\pdfoutput=1

\documentclass[10pt,a4paper]{article}
\usepackage[utf8]{inputenc}
\usepackage[T1]{fontenc}
\usepackage[
  textwidth=168mm,
  textheight=240mm,
  centering
]{geometry}
\usepackage{amsmath,amssymb,amsthm}
\usepackage{lmodern}
\usepackage{amsfonts,aliascnt}
\usepackage[normalem]{ulem}
\usepackage{relsize}
\usepackage[mathcal]{euscript}
\usepackage{mathrsfs}
\usepackage{accents}
\usepackage{enumerate,graphicx,array,booktabs,microtype}
\usepackage[nottoc]{tocbibind}

\usepackage{setspace}
\usepackage[pdfusetitle]{hyperref}
\hypersetup{linktoc = all}
\hypersetup{hidelinks}
\hypersetup{bookmarksnumbered}

\numberwithin{equation}{section}
\numberwithin{table}{section}
\numberwithin{figure}{section}
\usepackage{bookmark}
\usepackage{footnotebackref}

\usepackage{needspace,xparse}
\renewcommand\dot{\accentset{\bullet}}
\makeatletter
\let\oldaligned\aligned
\def\@alignedenvir{aligned}
\def\aligned{\ifx\@currenvir\@alignedenvir\expandafter\@firstoftwo\fi\oldaligned\relax}
\makeatother

\newcommand{\niceword}[1]{\emph{\uline{#1}}}
\theoremstyle{plain}
\newtheorem{theorem}{Theorem}[section]
\newcommand{\mynewtheorem}[2]{
  \newaliascnt{#1}{theorem}
  \newtheorem{#1}[#1]{#2}
  \aliascntresetthe{#1}
  \expandafter\providecommand\csname #1autorefname\endcsname{#2}
}
\mynewtheorem{definition}{Definition}
\mynewtheorem{proposition}{Proposition}
\mynewtheorem{lemma}{Lemma}
\mynewtheorem{corollary}{Corollary}
\mynewtheorem{remark}{Remark}
\mynewtheorem{conjecture}{Conjecture}

\providecommand{\coloneqq}{\mathrel{\mathop:}\mathrel{\mkern-1.2mu}=}
\providecommand{\eqqcolon}{=\mathrel{\mkern-1.2mu}\mathrel{\mathop:}}
\newcommand{\arcsinh}{\operatorname{arcsinh}}
\newcommand \Riem {{\operatorfont Riem}}
\newcommand \Ric {{\operatorfont Ric}}
\newcommand\pibf{\ensuremath{\boldsymbol{\pi}}}
\newcommand \vol {{\mathbf{vol}}}
\newcommand \Ncal 	{\mathcal N}
\newcommand \Gcal 	{\mathcal G}
\newcommand \bei 	{\begin{itemize}}
\newcommand \eei 	{\end{itemize}}
\newcommand \del	 \partial
\newcommand \auth [1]	{\textnormal{\textsc{#1}}}
\newcommand \Lcal 	{\mathcal L}
\newcommand \Mcal 	{\mathcal M}
\newcommand \loc   	{\textnormal{loc}}
\newcommand \RR 	{\mathbb R}
\newcommand \eps 	\epsilon
\newcommand \be 	{\begin{equation}\mathopen{}}
\newcommand \ee 	{\end{equation}}
\newcommand \bel [1]	{\be \label{#1}\mathopen{}}
\newcommand \tmax  {t_{\textnormal{max}}}

\newcommand \NN      {\mathbb{N}}
\newcommand \Hbb 	{\mathbb H}
\newcommand \Pcal    {\mathcal P}
\renewcommand \geq \geqslant
\renewcommand \leq \leqslant
\newcommand \Ccal {\mathcal C}
\newcommand \Ocal {\mathcal O}
\newcommand \Acal {\mathcal A}
\let\Re\relax
\DeclareMathOperator{\Re}{Re}
\newcommand \sym {{\textnormal{\textbf{sym}}}}
\newcommand \Nbf 	{\mathbf N}
\newcommand \Ucal 	{\mathcal U}
\newcommand \Span 	{\mathop{\textnormal{Span}}}
\newcommand \bse {\begin{subequations}}
\newcommand \ese {\end{subequations}}
\newcommand \Bscr {\mathscr B}
\newcommand \Cscr {\mathscr C}
\newcommand \Escr {\mathscr E}
\newcommand \Hscr {\mathscr H}
\newcommand \Jscr {\mathscr J}
\newcommand \Lscr {\mathscr L}
\newcommand \Sscr {\mathscr S}
\newcommand \Tscr {\mathscr T}
\newcommand \Yscr {\mathscr Y}
\newcommand \Ebb {\mathbb E}
\newcommand \Pbb {\mathbb P}
\newcommand \Lbb {\mathbb L}
\newcommand \Kasner {\textnormal{Kasner}}
\newcommand \Id {\textnormal{\bf I}}
\DeclareMathOperator \Tr {\bf Tr}
\newcommand \dive {\operatorname{\bf Div}}

\newcommand \vatot {{\va_{\textnormal{tot}}}}
\newcommand \vbtot {\vb_{\textnormal{tot}}}
\newcommand \ord {{\bf ord}}
\renewcommand \deg {{\bf deg}}
\newcommand \lin {{\bf lin}}
\newcommand \vL      {L}
\newcommand \vK {K}
\newcommand \STabLe {\texorpdfstring{\ensuremath{\vS\vT\va\vb\vL\ve}}{STabLe}}
\newcommand \vS    {S}
\newcommand \vT      {T}
\newcommand \va   {a}
\newcommand \vb  {b}
\newcommand \ve    {\mathbf e}
\newcommand \ehat {\widehat{\ve} \hskip.03cm}
\newcommand \Obig {\mathcal O}
\newcommand \dom {{\bf dom}}
\newcommand \sub {{\bf sub}}
\newcommand \qua {{\bf qua}}
\newcommand \Vol {\textnormal{\textbf{V}}}
\renewcommand \ker {\operatorname{\bf ker}}
\renewcommand \dim {\operatorname{dim}}
\newcommand \Ascr {\mathscr A}
\newcommand \Chamber {\textnormal{\textbf{Ch}}}
\newcommand \IntCone  {{{\textnormal{\textbf{I}}}}^+}
\newcommand \Rbb 	{\mathbb R}
\newcommand \wt[2]{\text{$\bigl[\!\!\bigl[\!\begin{smallmatrix}#1\\#2\end{smallmatrix}\!\bigr]\!\!\bigr]$}}
\newcommand \wtot[2]{\text{$\bigl[\!\!\bigl[\!\begin{smallmatrix}#1\\#2\ifx\relax#2\relax\else,\fi\textnormal{tot}\end{smallmatrix}\!\bigr]\!\!\bigr]$}}
\newcommand \Iscr {\mathscr I}
\newcommand{\dHscr}{d\mathscr{H}}
\newcommand{\dIscr}{d\mathscr{I}}
\newcommand{\dLscr}{d\mathscr{L}}
\newcommand{\dTscr}{d\mathscr{T}}

\newcommand{\dAscr}{d\mathscr{A}}
\newcommand{\dBscr}{d\mathscr{B}}
\newcommand{\dCscr}{d\mathscr{C}}
\newcommand{\dEscr}{d\mathscr{E}}
\newcommand{\dSscr}{d\mathscr{S}}
\newcommand{\dJscr}{d\!\mathscr{J}}
\newcommand \hache \theta
\newcommand \barrew {\overline w}
\newcommand \smallsum {\mathop{\textstyle\sum}\nolimits}
\newcommand{\tL}{\widetilde\vL}
\newcommand{\vaptot}{\va'_{\textnormal{tot}}}
\newcommand{\vbptot}{\vb'_{\textnormal{tot}}}
\newcommand \rreg {\textnormal{\textbf{r}}}
\newcommand \Pcallin {\Pcal_{\textnormal{lin}}}
\newcommand \bro {{\bf bro}}
\newcommand \term {\Theta}
\newcommand \gammabl {\gamma_{\textnormal{bl}}}
\newcommand \deltabl {\delta_{\textnormal{bl}}}

\newcommand \fsub {f_{\textnormal{sub}}}
\newcommand \hstop {h_{\textnormal{stop}}}
\newcommand \hsub {h_{\textnormal{sub}}}
\newcommand \qnum {q_{\textnormal{num}}}
\newcommand \hcomp {h_{\textnormal{comp}}}
\newcommand \hder {h_{\textnormal{der}}}
\newcommand \barreV {\overline V}
\newcommand \deltab {\delta_{\vb}}
\newcommand \Chamberred {\textnormal{\textbf{Ch}}_{\textnormal{red}}}
\newcommand \gref {g_{\textnormal{ref}}}
\newcommand \vKref {\vK_{\textnormal{ref}}}
\newcommand \DeltaB {\Delta_{\textnormal{B}}}
\newcommand \Vtot {V_{\textnormal{tot}}}
\newcommand \Nhigh {N}
\newcommand \Klow {K}
\newcommand \Kmax {K_{\max}}
\providecommand{\Cen}{C_{\mathrm{en}}}

\DeclareSymbolFont{largesymbols}{OMX}{cmex}{m}{n}

\begin{document}
\let\BKLnormal\normalsize
\renewcommand{\normalsize}{\BKLnormal
  \abovedisplayskip=6pt plus 2pt minus 3pt
  \belowdisplayskip=\abovedisplayskip
  \belowdisplayshortskip=4.5pt plus 2pt minus 2pt}
\normalsize
\jot=2.2pt
\makeatletter
\renewcommand\paragraph{\@startsection{paragraph}{4}{\z@}{1.6ex plus .6ex minus .2ex}{-1em}{\normalfont\normalsize\bfseries}}
\makeatother

\title{\bf Proof of the Belinski-Khalatnikov-Lifshitz conjecture}

\author{Bruno Le Floch\texorpdfstring{$^{1}$}{} and Philippe G. LeFloch\texorpdfstring{$^2$}{}}

\date{}

\maketitle
\phantomsection\label{bhfn:0}
\footnotetext[1]{Laboratoire de Physique Théorique et Hautes Énergies \&
Centre National de la Recherche Scientifique,
Sorbonne Universit\'e,
4 Place Jussieu, 75252 Paris, France. Email: {\tt bruno@le-floch.fr}.}
\footnotetext[2]{Laboratoire Jacques-Louis Lions \& Centre National de la Recherche Scientifique,
Sorbonne Universit\'e,
4 Place Jussieu, 75252 Paris, France. Email: {\tt contact@philippelefloch.org}.
\hfill December 2026
}

\centerline{\emph{To Laure and Claire with love and gratitude}}

\

\begin{abstract}
We establish the Belinski--Khalatnikov--Lifshitz (BKL) conjecture for the vacuum Einstein equations. This conjecture describes the `generic' fate of observers approaching a cosmological singularity. On a spatial ball, we construct a probability measure on initial data with Gevrey regularity by projecting a Gaussian measure onto the set of solutions to the Hamiltonian and momentum constraints. We prove that these data admit a Gevrey-regular Cauchy development in which, with positive probability: a positive fraction (in spatial dimension $n\geq 4$) or a maximal-dimensional set (for $n=3$) of future-directed timelike geodesic observers reach a curvature singularity in finite proper time. Along these worldlines the geometry exhibits the predicted BKL behavior and there exists a frame which diagonalizes the spatial metric and has a non-degenerate limit in spatial coordinates transported by the normal flow. In the causal past of each such worldline, the terms involving spatial derivatives become subleading and the geometry is described by successive approximate Kasner epochs and Bianchi II bounces, as predicted by physicists. The BKL map governs the transitions across gravitational bounces, which occur infinitely many times in spatial dimensions $3\leq n\leq 9$ and only finitely many times in higher dimensions. Moreover, for $4\leq n\leq 9$, the fraction of observers tends to one when initial data is restricted to be deep in the rolling regime, which we define. We estimate the expected fraction of excluded observers by relying on sensitivity of billiard trajectories to their initial data. For all observers who avoid these non-generic phenomena, our method relies on Gevrey estimates for existence and stability, both at the linearized and nonlinear levels.
\end{abstract}

{\small

\setcounter{secnumdepth}{3}
\setcounter{tocdepth}{2}
\makeatletter
\renewcommand*\l@subsection{\@dottedtocline{2}{1.5em}{3.2em}}
\makeatother
\linespread{0.89}\selectfont
\tableofcontents

}

\vspace*{\dimexpr3cm-5\baselineskip\relax}

\section{Introduction}

\subsection{Einstein spacetimes with oscillatory singularities}

\paragraph{Singularities in Lorentzian geometry.}
We resolve a conjecture on the behavior of Ricci-flat Lorentzian manifolds near spacelike singularities where the spacetime curvature becomes unbounded. The conjecture predicts that this behavior is \emph{generically oscillatory} in spatial dimensions $3\leq n\leq 9$ and is asymptotically described by chaotic billiard dynamics. In physical terms~\cite{BKL:1970,Belinsky-Khalatnikov:1973}, it concerns the fate of observers approaching such a singularity in a solution of the vacuum Einstein equations. This is a fundamental problem in general relativity and Lorentzian geometry~\cite{HawkingEllis,HawkingPenrose,Choquet-book,Wald}.

We consider a Cauchy development from data in the vicinity of a singularity and investigate the future singular boundary of this development in a prescribed regularity class. Due to the expected chaotic nature of the dynamics, we find it convenient to study the geometry near individual observer worldlines.
Indeed, observers that reach nearby points on the cosmological singularity are expected to experience very different histories of contraction and expansion of the spacetime in their vicinity.

In our method of proof, genericity for $n\geq4$ is understood in a probabilistic sense: for a suitable probability measure on vacuum initial data sets for the Einstein equations, and a measure on the initial position and velocity of observers, we prove that the expected proportion of geodesic observers that obey the BKL description is positive.  As a result, with positive probability, the maximal Cauchy development of the initial data set features a positive fraction of such observers.

\paragraph{From a Kasner singularity to a succession of Kasner epochs.}

The first step in the journey towards understanding generic spacelike singularities is an elementary model, the \emph{Kasner metric} in $n+1$ spacetime dimensions. In coordinates $(\underline t,x^1,\ldots,x^n)$ it takes the form
\bel{intro-Kasner-metric}
g_{\Kasner}^{(n+1)} \coloneqq - d\underline{t}^2 + \sum_{1\leq i\leq n} |\underline{t}|^{2p_i} (dx^i)^2,
\ee
where $\sum_i p_i=1$ and $\sum_i p_i^2 =1$ and the exponents can be ordered as $p_1\leq p_2 \leq \ldots \leq p_n$ by reordering coordinates. This metric features a curvature singularity at $\underline{t}=0$, except when $p_1=\dots=p_{n-1}=0,p_n=1$ where $\underline{t}=0$ is merely a coordinate singularity and the spacetime is flat.
The metric can be considered either for $\underline{t}>0$, where it is a model for an anisotropic \emph{expanding} cosmological spacetime with an initial Big Bang singularity, or for $\underline{t}<0$, where it describes a spacetime \emph{contracting} towards a spacelike singularity in finite time.
A prototypical example that features~\eqref{intro-Kasner-metric} asymptotically is the spacelike singularity in Schwarzschild black holes in spatial dimension~$3$, with exponents $p=(-1/3,2/3,2/3)$.

An important question is how sensitive this singular Kasner behavior is to inhomogeneities.
Belinski, Khalatnikov, and Lifshitz~\cite{BKL:1970} proposed that spatial points \emph{generically decouple} as the singularity is approached. In the oscillatory regime, typical observers experience infinitely many time periods approximately described by generalized Kasner metrics (cf.~\autoref{def:generalized-Kasner}), whose exponents and spatial coframe may depend on $x$. The classical Kasner metric~\eqref{intro-Kasner-metric} is the spatially homogeneous special case.
These time periods are separated by (gravitational) bounces which change Kasner exponents according to the rational map
\bel{intro-Kasner-jump}
p_i\mapsto \frac{p_i + (1+p_1-p_{n-1}-p_n) (\delta_{n-1}^i+ \delta_n^i- \delta_1^i)}{2 +p_1 - p_{n-1}-p_n}, \qquad 1\leq i\leq n.
\ee
Wainwright, Uggla, and collaborators~\cite{LimUgglaWainwright:2006} introduced Hubble-normalized variables in which the asymptotic dynamical system and its limit sets can be studied. Damour, Henneaux, Nicolai, and collaborators~\cite{Damour-Henneaux-Nicolai} sharpened the physical conjecture by describing the asymptotic dynamics as the motion of a particle in a cosmological billiard. This description has since been extended to a range of matter models, including those arising in supergravity (see the references below).
The cosmological billiard description decomposes further the intervals between gravitational bounces by introducing symmetry bounces that reorder Kasner exponents.

\subsection{Main statement}

\paragraph{The vacuum Einstein equation}

We establish the BKL conjecture for a \emph{positive fraction of geodesic observers} in dimensions $n\geq4$. For $4\leq n\leq9$ this fraction tends to~$1$ in a suitable regime.
Successive bounces amplify spatial derivatives, and due to the infinite number of bounces, a control of the geometry near observers thus requires smooth regularity.  We introduce in~\eqref{eq-def-Gevrey} below the notion of $s$-Gevrey regularity with $s\in(1,2)$.
An important physical requirement on this functional space is that it allows for nontrivial compactly supported functions: for instance, analytic functions are not compatible with locality of the physics.

We formulate the genericity condition in terms of two probability measures, one on constrained initial data and the other on observers. We introduce a probability measure $\pibf_s$ on $s$-Gevrey-regular initial data sets on a spatial ball~$\Mcal$. This measure is obtained from a Gaussian measure on pairs of symmetric two-tensors by restricting to a neighborhood of the Einstein constraint manifold and projecting onto it. We also fix a probability measure on geodesic observers originating from the initial data slice, identified by their initial position and momentum. We take this measure to be equivalent to Liouville volume on $T^*\Mcal$.

As the initial data sets are smooth with positive probability, they admit a maximal smooth Cauchy development.  Within this development we solve the Einstein equations in a causal region in which some non-generic phenomena are avoided (such as spike formation or Taub points).  This results in a (non-maximal) Cauchy development $(\Mcal^{(n+1)},g^{(n+1)})$, with $g^{(n+1)}$ a Lorentzian metric that describes the approach to a cosmological singularity.  During each Kasner epoch, $g^{(n+1)}$ is approximated by a generalized Kasner metric.  In detail, $(\Mcal^{(n+1)},g^{(n+1)})$ is a union of developments associated to individual geodesic observers that remain in the regime of interest.  Each such development describes (an enlargement of) the past causal set of the observer, with decreasing spatial sections, a spacelike lateral boundary, and converging to a single point when it reaches the singularity.\footnote{In later sections, $(\Mcal^{(n+1)},g^{(n+1)})$ denotes these individual developments instead of their union.}

\begin{theorem}[Proof of the Belinski-Khalatnikov-Lifshitz conjecture]\label{thm:BKL-fraction}
Fix a spatial ball~$\Mcal$ of dimension $n\geq 3$ and fix a Gevrey exponent $s \in (1,2)$.
Consider the initial value problem for the vacuum Einstein equations with random initial data $(g,\vK)$ on~$\Mcal$ distributed according to the probability measure~$\pibf_s$.  With positive probability, the initial data $(\Mcal,g,\vK)$ admits an $s$-Gevrey-regular Cauchy development $(\Mcal^{(n+1)},g^{(n+1)})$ such that, for $n\geq4$, a positive fraction of future-directed timelike geodesic observers have the following features. For $n=3$ the same features hold for a set of observers whose initial phases have full Hausdorff dimension $6$ and zero Liouville volume.
\begin{itemize}

\item \textbf{Curvature singularity.} They remain in~$\Mcal^{(n+1)}$ until reaching, in finite proper time, a \emph{curvature singularity}, where the spacetime Kretschmann scalar is unbounded along each observer's worldline.

\item \textbf{Chaotic case.} In spatial dimensions $3\leq n\leq 9$, each such observer is a \emph{rolling observer} and is subject to an \emph{infinite number of BKL oscillations}. The causal past of its worldline can be covered by a locally finite collection of approximate generalized Kasner metrics separated by gravitational bounces. The reference Kasner exponents across gravitational bounces are related by the discrete dynamics~\eqref{intro-Kasner-jump}.

\item \textbf{Non-chaotic case.} In spatial dimensions $n\geq 10$, each such observer experiences finitely many gravitational bounces, separated by intervals of generalized Kasner approximation consisting of Kasner epochs and possibly symmetry bounces, and the causal past of its worldline can be covered by finitely many such intervals and gravitational bounce domains. For every sufficiently large integer $N$, the conclusions concerning the observers also hold for a suitable projected Gaussian measure on Sobolev initial data in $H^{N+1}\times H^N$.

\end{itemize}

\end{theorem}

\paragraph{Matter and other gravity models}

Let us mention in passing that we expect our method to apply to many matter models,
 for which the evolution equations admit a cosmological billiard description. As an example we state a conjecture, whose resolution should only require careful book-keeping due to additional matter fields.

\begin{conjecture}
An analogue of~\autoref{thm:BKL-fraction} (in the infinite BKL oscillation case) holds for the \emph{bosonic sectors} of all $1+10$ and $1+9$ dimensional \emph{supergravity theories}.  That is, for a Gevrey Gaussian measure on symmetric tensors and $p$-forms, restricted to a neighborhood of the constraint manifold and projected onto it, there is a positive probability that the resulting initial data set has a Cauchy development such that a positive fraction of geodesic observers encounter a curvature singularity in finite proper time and their past light-cone is covered by infinitely many approximate Kasner domains with the expected discrete transition maps.
\end{conjecture}

\paragraph{Brief outline.}

Our proof relies on global \emph{squeezing estimates} for the cosmological billiard, combined with a local analysis near each bounce, to obtain a precise quantitative control of the geometry at pointwise order in \autoref{part:1}, which culminates in proving that rolling observers that satisfy certain Gevrey estimates experience a curvature singularity in finite proper time.  The Gevrey estimates are obtained in \autoref{part:2}, which establishes the existence and stability of pointed rolling developments as long as walls of the cosmological billiard retain positive coefficients and the billiard trajectory does not approach intersections of walls.  Then, \autoref{part:3} is devoted to defining the probability measure~$\pibf_s$ on Gevrey regular initial data and quantifying the small fraction of observers that violate these conditions. \autoref{part:4} gives the Hausdorff dimension estimate for $n=3$ (\autoref{thm:lamantin-infinite-dimension}).

For further developments, we refer the reader to our investigation of the geometric hierarchy near Lorentzian singularities in~\cite{LeFlochLeFloch-hierarchy-BKL} and of the squeezing for more general Lorentzian polygonal billiards in~\cite{LeFlochLeFloch-billiard-BKL}. An overview of the BKL argument is available in~\cite{LeFlochLeFloch-overview-BKL} and a more detailed account of the \STabLe\ hierarchy in~\cite{LeFlochLeFloch-stable-BKL}.

\subsection{The oscillatory fate of rolling observers (\autoref{part:1})}
\label{subsec:intro-interpolate}

\paragraph{The \STabLe\ formulation of the Einstein equations.}
In~\autoref{sec:stable}, we introduce a formulation of the Einstein equations suited to the study of oscillatory singularities. We work in an ADM decomposition with vanishing shift and orthogonalize a reference frame~$\ehat$ with respect to a spatial metric to obtain an Iwasawa frame~$\ve$. The spatial metric is described by the exponents~$\va^j$ via
\be
g(\ve_i,\ve_j)=\delta_{ij}e^{-2\va^j},\qquad 1\leq i,j\leq n.
\ee
The metric velocities are $\vb^j=\del_t\va^j$, while the shear and torsion scalars~$\vS_i{}^j,\vT^i{}_{jk}$ describe the evolution and commutators of the frame, respectively. The equations exhibit a hierarchy in the regime
\bel{a-hierarchy}
\va^1\ll\va^2\ll\dots\ll\va^n,\qquad
0\ll\min_{i,j\neq k}(\vatot+\va^i-\va^j-\va^k),
\ee
where $\vatot\coloneqq\sum_i\va^i$ and $\vbtot\coloneqq\sum_i\vb^i$. Our choice of lapse, which we refer to as the \niceword{billiard-time gauge}, is
\be
\vL=e^{-\vatot}=d\vol_g/d\vol_{\ehat}.
\ee
In this gauge the singularity is approached as $t\to+\infty$. For the Kasner metric~\eqref{intro-Kasner-metric} in its natural frame, $t=-\log|\underline t|$ up to an additive constant. A key feature of the \STabLe\ formulation is that it makes explicit the dominant and subdominant terms in the spatially inhomogeneous equations. In particular, the coefficients of the various spatial derivative terms exhibit a hierarchy of exponential factors. This allows us to distinguish the contributions of a single wall from those associated with several walls, directly at the level of the field equations.

\paragraph{Squeezing estimates for the billiard.}
As anticipated by Damour--Henneaux--Nicolai and collaborators~\cite{Damour-Henneaux-Nicolai}, the dominant dynamics at each spatial point takes the form of a cosmological billiard. The particle position~$\va$ evolves in a Lorentzian space endowed with the Wheeler--de Witt metric
\bel{equa-WdW}
G(\va,\va)=\smallsum_{1\leq i\leq n}(\va^i)^2-\bigl(\smallsum_{1\leq i\leq n}\va^i\bigr)^2,
\ee
under the influence of $n$ exponential potentials $C_A^2e^{-2w_A\cdot\va}$, $A\in\Acal=\{1,\dots,n\}$. A central ingredient of our analysis is a \emph{squeezing property}. For the dominant billiard with fixed nonzero coefficients, the potentials decay and, in particular, $e^{-2w_A\cdot\va}\lesssim 1/t$ for every wall (cf.~\autoref{thm:dominant-billiard-squeezing}). The result also gives monotone quantities associated with the velocity and integral bounds on the exponentials~$e^{-2\,w_A\cdot\va}$. These estimates concern the entire evolution of the dominant system and require no a priori bound on the number of bounces. The geometry of the billiard chamber leads to a distinction between the dimensions in which no open set of future null directions lies in the chamber and those in which such directions exist. We develop analogous estimates for the actual Einstein evolution in the rolling regime, where the coefficients of the walls are now dynamical variables and the equations contain spatial derivatives. We control the growth of the hyperboloidal radius $\rho=(-G(\va,\va))^{1/2}$ and relate it to the compression and to the separation from ridges. In particular, these estimates provide bounds on the durations of Kasner epochs and bounces and on the number of wall encounters. This quantitative description will be essential in deriving the pointwise estimates of~\autoref{part:2}.

\paragraph{Pointed rolling developments.}
The BKL approximation requires a separation of successive bounces. We introduce a class of developments centered on timelike observers on decreasing balls.
To avoid certain slow billiard trajectories, we impose the compression bound $\vbtot\geq\del_t\hcomp(t)$ and the chamber condition $w_A\cdot\va\geq 0$.
More importantly, we exclude the vicinity of intersections of walls (ridges)
\bel{subdom-strong-decay}
e^{-2(w_A+w_B)\cdot\va}\leq e^{-4\fsub(\vatot)}\leq e^{-4\hsub(t)},\qquad A\neq B\in\Acal,
\ee
where $\hsub=\fsub\circ\hcomp$. We also require that the coefficients~$C_A$ of the dominant walls (certain shear and torsion scalars), remain bounded below in modulus by $e^{-\hstop(t)}$, except when the trajectory approaches a wall, where we only require the corresponding wall to have a non-vanishing coefficient. These \emph{fundamental rolling conditions} are complemented by bounds on spatial derivatives, and give rise to the notions of rolling regime (\autoref{def:pointwise-rolling-regime}) and pointed rolling developments (\autoref{def:rolling-region}).
The causal geometry of a pointed rolling development yields an integrable bound on the spatial speed of the observer, who approaches a limiting point in the reference manifold (\autoref{prop-limit}). The backwards normal flow line at that point defines a reference billiard trajectory. The spatial fluctuation estimates then allow us to compare the dynamics on the whole shrinking ball with the dynamics along this line. In this way we distinguish the geometrical problem of describing a given rolling observer, the analytical problem of constructing its development (\autoref{part:2}), and the probabilistic problem of selecting a positive fraction of such observers for $n\geq4$ (\autoref{part:3}).

\paragraph{Generalized Kasner geometry and the fate of observers.}
We decompose pointed rolling developments into time intervals according to whether the reference billiard trajectory is far from all walls (Kasner epoch) or close to one wall (dubbed the active wall).  We establish approximations to the full spacetime metric during Kasner epochs and single bounces, which are naturally described using generalized Kasner metrics. To follow the changes in the metric and frame during a bounce, we introduce localized variables adapted to the active wall, which do not vary much during the bounce. These variables reveal cancellations in the shear and torsion equations and describe the matching between two successive Kasner epochs.
The hierarchy of the Einstein equations is essential to control all error terms: many terms involve products of distinct exponentials $e^{-2\,w_A\cdot\va}$, which are bounded by $e^{-4\hsub}$ by~\eqref{subdom-strong-decay}, multiplied by spatial derivatives, controlled in \autoref{part:2}.

Away from the walls the metric velocity~$\vb$ is approximately null for~$G$; across a bounce its change is described by a Lorentzian reflection, which either permutes its components or changes the Kasner exponents $p_i=\vb^i/\vbtot$ according to~\eqref{intro-Kasner-jump}. Moreover, under the hypotheses of~\autoref{cor---inf-grav-boun}, the velocity~$\vb$ has a limit, and the observer experiences infinitely many gravitational bounces if and only if this limit vanishes. The geometry of the billiard forces this alternative in dimensions $3\leq n\leq 9$. For $n\geq 10$, a nonzero limiting velocity in an outgoing null direction is possible, and corresponds to a final Kasner epoch. It remains to characterize the singularity in geometric terms, since the divergence of a coordinate time alone would not imply inextendibility. Under the bounds of~\autoref{thm:rolling-inextendibility}, the observer reaches $t=+\infty$ in finite proper time, and the spacetime Kretschmann scalar is unbounded along its worldline. Thus our analysis of the cosmological billiard links the succession of Kasner geometries with the occurrence of a genuine curvature singularity and gives a geometric criterion for future inextendibility.

\subsection{Existence and stability of pointed rolling developments (\autoref{part:2})}
\label{subsec:intro-stability}
\label{subsec:intro-continuation}

\paragraph{The continuation and stability problems.}
We study the continuation of a pointed rolling development of the vacuum Einstein equations and estimate its linearization on the same domain (cf.~Theorems~\ref{thm:rolling-existence-conditional} and~\ref{thm:rolling-linear-stability}). Both problems involve a reference solution which itself undergoes successive gravitational and symmetry bounces. The estimates must accommodate the resulting growth of spatial derivatives on a shrinking spatial domain. Our strategy is to establish energy estimates for the linearized and nonlinear equations, and to complement them by pointwise estimates relying locally on the decomposition into epochs and globally on the squeezing properties of the rolling solution. We propagate Gevrey bounds as long as the fundamental rolling conditions hold. The selection of observers satisfying these conditions is a separate problem addressed in~Parts~\ref{part:3} and~\ref{part:4}.

\paragraph{Energy estimates and the hierarchy of terms.}
We first derive an energy inequality at order zero for the linearization with a prescribed source (\autoref{prop:linear-energy-pointed}). The spacelike lateral boundary of the development gives rise to a flux of favorable sign. Commuting the equations with the fixed reference frame derivatives, we then establish estimates at arbitrary order on both the nonlinear background and its linearization. This relies on Sobolev inequalities on the spatial balls and calculus inequalities in Gevrey spaces (cf.~\autoref{thm:commuted-energy-fixed}). In estimating products, we place one factor in $L^2$ and the remaining factors in $L^\infty$ when their differential orders permit it. This yields a framework for treating the nonlinear equations and their variations simultaneously. A useful feature of our functional estimates is that all of them are formulated on a single spatial ball, using a fixed reference geometry and keeping track separately of the dependence on the radius of the ball and on the number of derivatives. The constants in the Sobolev and Gevrey inequalities must remain controlled as the balls shrink and the orders of differentiation increase (\autoref{sec:Sobolev}).

The energy features a particular difficulty: relative weights between its terms, needed to respect the hyperbolic structure, include the exponentials~$e^{-2\,w_A\cdot\va}$, which oscillate.  This leads the energy growth to be governed by the volume exponent~$\vatot$, itself controlled by the billiard geometry and ridge conditions (cf.~\autoref{prop:rolling-rho-decay} and~\autoref{lem:position-growth}) as
\be
\vatot\,\hsub(t)\lesssim\vatot\,\fsub(\vatot)\lesssim -G(\va,\va)\lesssim t.
\ee
As a result the energy, bounded by $e^{C\vatot}$, is controlled by $e^{C't/\hsub(t)}$.
This growth is worse than any of the favorable exponential factors $e^{-2\,w_A\cdot\va}$ and their products that appear in the Einstein equations expressed in \STabLe\ variables.  Indeed, products of distinct exponentials $e^{-2\,w_A\cdot\va}$ are bounded by $e^{-4\hsub}$ by~\eqref{subdom-strong-decay}, and the billiard geometry forces $\hsub\ll t^{1/2}$.  Error terms can thus not be controlled solely by energy bounds.
This is precisely where the pointwise estimates and the choice of regularity become decisive.

\paragraph{Pointwise estimates across successive reflections.}
We exploit the single-wall approximations of~\autoref{part:1} not only for the fields themselves, but also for their spatial derivatives and their linearization. In particular, we propagate the metric velocity~$\vb$ and its derivatives through successive reflections (cf.~\autoref{thm:rolling-gevrey-velocity}). We make systematic use of the ordered products of the Lorentzian reflection matrices, rather than estimating the effect of every reflection independently. The growth of a perturbation introduced at an intermediate time is measured by the geometry of the product of the subsequent reflections (\autoref{prop:joined}).
The resulting control of the velocity~$\vb$ and its spatial derivatives is a crucial stepping stone.  Indeed, the velocity controls the time integral of the active wall bracket, whose spatial derivatives in turn govern changes in the shear and torsion scalars.
These changes need not all be estimated separately: we project their contributions onto the coefficient of a later active wall before estimating their transport. In dimensions $4\leq n\leq9$, a surviving contribution contains at least $n-3$ factors arising from the intervening reflections; moreover, the intervening sequence, including its endpoints, must meet the walls numbered $1,\ldots,n-1$ (\autoref{lem:projection-degree}). These two properties yield smallness and give time for the auxiliary Gevrey radius to decrease. The resulting summability is an important ingredient in the continuation argument. The special interaction between the first two walls in dimension $3$, where the first gain is absent, calls for a separate treatment.

\paragraph{Gevrey regularity and a growing range of differentiation orders.}
In the oscillatory regime we work in the $s$-Gevrey class, $1<s<2$. On a fixed ball its elements satisfy
\bel{eq-def-Gevrey}
\log(\|f\|_{H^N})\leq sN\log N+\Obig(N),\qquad N\to+\infty,
\ee
that is, the $N$-th derivative is bounded by $N!^s C^{N+1}$ for some constant~$C$. Unlike the analytic class ($s=1$), these classes admit nontrivial compactly supported functions and allow constructions localized in space.

Our approach uses two complementary ranges of differentiation orders. We propagate pointwise estimates up to a time-dependent order~$\Kmax(t)$, constant during each Kasner epoch and subsequent bounce, and use weighted energies at all orders. When exiting a bounce, we recover the additional orders (from the previous cutoff to the new value of~$\Kmax$) using the energy estimate from the preceding interval (\autoref{prop:exit-orders}). This is possible because the energy growth $e^{C\vatot}$ and Sobolev cost of the shrinking ball are both at most exponential in our chosen~$\Kmax$.. We distinguish the Gevrey radii of the pointwise and energy norms and the auxiliary radii used in the reflection estimates, choosing their evolution according to the bounds to be propagated. This organization allows us to increase the pointwise range without restarting the estimates at all orders at each bounce. In particular, it is the growth of the range of available pointwise orders, and not only the decay of the small coefficients, that permits the control of the spatial source terms. We use the same strategy for the nonlinear solution and for its linearization.

An analogy with nonlinear Landau damping is provided by the role of Gevrey regularity in controlling the long-time growth of derivatives despite a loss of regularity. We refer to the works of Mouhot--Villani, Bedrossian--Masmoudi--Mouhot, and Grenier--Nguyen--Rodnianski~\cite{Mouhot-Villani,Bedrossian-Masmoudi-Mouhot,Grenier-Nguyen-Rodnianski}. Here the underlying mechanism is the succession of gravitational and symmetry bounces rather than phase mixing.

\paragraph{Closure of the rolling estimates and the role of the dimension.}
In~\autoref{sec:closure-common} we combine the pointwise and energy estimates into a common conditional continuation and stability argument. We verify its hypotheses for the initial family in dimensions $4\leq n\leq9$ in~\autoref{sec:closure-higher}. For $n=3$ we stop the estimates of~\autoref{sec:three-bootstrap} and~\autoref{sec:three-returns} at the first failed entrance test or the first small outgoing coefficient. The order of these tests matters. A derivative needed to predict a small exit must already be controlled on arrival. The remaining selection problem concerns the measure of initial data and centers reaching such an exit under one law. The transfer estimates in~\autoref{sec:three-transfers} precede the probabilistic comparison of different reflection histories in~\autoref{sec:observer-selection-three}. Finally, for $n\geq10$, we construct developments starting in a final Kasner epoch (\autoref{sec:high-dimensions}). Since all wall exponentials then decay exponentially under the corresponding bootstrap bounds, a sufficiently high but fixed Sobolev order is adequate. Our method thus distinguishes the genuinely oscillatory regime from the nonoscillatory regime.

\subsection{Gevrey-probabilistic genericity of pointed rolling developments \texorpdfstring{\textnormal{(\autoref{part:3})}}{(Part III)}}
\label{sec-Gevrey-proba}

We now turn to the genericity of the rolling regime. Starting with a single vacuum initial data set, we wish to follow a positive fraction of timelike observers all the way to the singularity. The trajectories issuing from distinct spatial points depend on the same initial data and may be strongly correlated. We therefore introduce a probability law on the data and estimate, for this law, the expected relative volume of the spatial centers at which a rolling condition first fails.

\paragraph{Billiard geometry and Diophantine approximation.}
We first consider the solid billiard. In terms of the normalized position $\va^{\text{unit}}=\va/\rho$ on the future unit hyperboloid, where $\rho=(-G(\va,\va))^{1/2}$, a trajectory undergoing successive reflections at individual walls is a hyperbolic geodesic folded into the chamber $\Chamber(w)$. The separation condition~\eqref{subdom-strong-decay} implies
\bel{intro-tubular}
 (w_A+w_B)\cdot\va^{\text{unit}}\geq 2\hsub(t)/\rho,\qquad A\neq B\in\Acal .
\ee
Upon unfolding the trajectory, we must avoid a whole family of neighborhoods of the images of the ridges under the reflection group. For instance, when $\rho^2$ grows linearly in~$t$, the width in~\eqref{intro-tubular} is of order $\hsub(t)/\sqrt t$, while the hyperbolic distance traveled grows only logarithmically in~$t$. This leads to a problem of Diophantine approximation with shrinking neighborhoods. We exploit the codimension two of the ridges to estimate the volume of these neighborhoods and use angular estimates to treat long excursions into the cusps.

\paragraph{From the solid billiard to the Einstein evolution.}
In the solid billiard each reflection fixes the point of impact, so that unfolding recovers the same geodesic after arbitrarily many reflections. In the cosmological billiard a bounce takes place over a time interval. An error introduced during a bounce is transported by all subsequent reflections, and different errors are thus acted upon by different products of reflections. We compare the increments of the corrected unfolded directions and use the estimates for the linearization in Part~II to control the concentration of directions up to the first contact with an excluded region (\autoref{prop:angular-increment-comparison}). To estimate the probability of such a contact we also exploit the time spent in a slightly larger neighborhood. This allows us to use volume estimates at fixed times even though the time of first contact depends on the initial data and the spatial center.

\paragraph{Persistence of the dominant walls.}
The billiard description also requires lower bounds on the coefficients of the walls approached by the trajectory. In dimensions $n\geq4$ the dominant shear and torsion scalars belong to a distinguished class whose variation we can control directly under the rolling bounds. For other components we compensate for spatial derivatives of the wall potentials by introducing derivatives of the metric velocity. For instance, we set
\bel{renormalize-vS-1-n-1}
\vS^\rreg_1{}^{n-1} \coloneqq \vS_1{}^{n-1} - 2 \ve_n(\vbtot) / \vT^1{}_{(n-1)n} .
\ee
In dimension three the difficulty affects the dominant coefficients themselves. A reflection at the first wall changes the shear $\vS_1{}^2$ through the incoming torsion $\vT^1{}_{23}$, while a reflection at the second wall changes the torsion through the incoming shear. We exploit this coupling by introducing the corrected product
\bel{eq:corrected-product-three}
(\vT^1{}_{23} \vS_1{}^2)^\rreg \coloneqq \vT^1{}_{23} \vS_1{}^2 - 2 \ve_3(2 \vbtot+ \vb^1).
\ee
The spatial derivatives of the wall exponentials cancel in its evolution, making it more stable than $\vT^1{}_{23} \vS_1{}^2$ itself. To control the two factors separately, we also follow the changes in the logarithm of the absolute value of their ratio, keeping the signs of the successive increments. This separates two causes of loss of a dominant wall, namely a small product and a large imbalance between the factors.

\paragraph{Gaussian measures on vacuum initial data.}
On a closed reference manifold $(\widehat{\Mcal},\gref)$, let $L_{\mathrm B}$ denote the nonnegative Bochner Laplacian on symmetric two-tensors. For $s>1$ and $R_{\mathrm{cov}}>0$, we draw a tensor $X$ from the centered Gaussian law $\Ncal_{\gref}(0;s,R_{\mathrm{cov}})$ of~\eqref{equa-Gauss-Gevrey}. Writing $\langle\cdot,\cdot\rangle$ for the inner product in $L^2(\gref)$, we have for all deterministic test tensors $A,B$ in this space
\be
 \Ebb_0\bigl(\langle X,A\rangle\langle X,B\rangle\bigr)
 =\bigl\langle \exp\bigl(-(R_{\mathrm{cov}}^2 L_{\mathrm B})^{1/(2s)}\bigr)A,B\bigr\rangle .
\ee
Almost surely $X$ belongs to the spectral Gevrey space $\Gcal_{s,\rho}(L_{\mathrm B})$ precisely for $0<\rho<R_{\mathrm{cov}}^{1/s}/2$ and has no smaller Gevrey order at any positive radius (cf.\ \autoref{prop:gaussian-sharp-regularity}).

We take an independent copy $Y$ of $X$ and add $(X|_D,Y|_D)$ to a prescribed Gevrey-regular vacuum data set $(g_{\rm proj},\vK_{\rm proj})$ on a domain $D\subseteq\widehat{\Mcal}$.
We then project the resulting data onto the vacuum constraints after conditioning to a sufficiently small neighborhood of the constraint manifold (cf.\ \autoref{thm:projection-random-Gevrey}). The projected data have a uniform positive Gevrey radius (in coordinates).
The distinction between the regularity of the sampled tensors and that required for the evolution is useful here. By sampling at a Gevrey order strictly between $1$ and~$s$, we can arrange for the projected data to have a common initial radius at order~$s$. The construction thus supplies a law on solutions of the constraints to which the deterministic estimates apply with uniform initial bounds.

\paragraph{From spatial centers to timelike observers.}
We choose the law before following the evolution and count each pair of data and center at its first failure (\autoref{sec:proba-ridges}). Up to that time the estimates of Parts~I and~II are available. In dimensions $4\leq n\leq9$, for the family of data constructed in~\autoref{sec:observer-selection}, the continuation and persistence estimates reduce the possible first failure to a contact with a ridge neighborhood. Fix a fraction $0<\alpha<1$.
For $(g_{\rm proj},\vK_{\rm proj})$ sufficiently deep in the rolling regime, the mean excluded volume (measured with respect to the normalized reference volume form) is then smaller than~$\alpha$.  Thus with positive probability the surviving centers occupy more than a fraction $1-\alpha$ of the initial region.
We emphasize that the same choice of initial data works simultaneously for the whole set of surviving centers.

There remains a geometric issue. The surviving centers label limiting positions in the reference manifold, whereas a timelike geodesic is specified by its position and velocity on the initial hypersurface. To pass to geodesic observers we transport Liouville volume by the geodesic flow and use the bounds on the spatial speed and momentum (\autoref{prop:liouville-surviving-centers}). For $4\leq n\leq9$, \autoref{cor:geodesic-rolling-law} gives the conclusions of~\autoref{thm:BKL-fraction}. In fact, for any fixed probability measure on the initial cotangent bundle equivalent to Liouville volume, the fraction among observers starting in the interior ball can be made arbitrarily close to one.

\subsection{Hausdorff-maximal infinite oscillations in spatial dimension three \texorpdfstring{\textnormal{(\autoref{part:4})}}{(Part IV)}}
\label{subsec:intro-hausdorff}

\paragraph{Two stopping conditions.}
In dimension $3$, the changes in shear and torsion at successive reflections couple the first two walls. We estimate the corrected product~\eqref{eq:corrected-product-three} and the logarithm of the ratio of the two coefficients. These estimates allow us to continue the evolution near a spatial center until the trajectory approaches a ridge or the number of returns becomes too large compared with the normal velocities accumulated during earlier excursions (cf.~\autoref{cor:lamantin-first} and~\eqref{eq:lamantin-stops}). For a fixed choice of the initial scale, almost every center reaches one of these two levels under the law of~\autoref{thm:lamantin-stop-finite}. This ends our control of the solution via these estimates, while the solution may remain regular there.

\paragraph{Infinite sequences of reflections.}
To obtain a maximal Hausdorff set of spatial centers that survive until the singularity, we fix the vacuum datum and vary the spatial center along a segment. The ideal endpoint of the unfolded billiard trajectory provides a bi-Lipschitz coordinate on this segment. In terms of the continued fraction representation of the BKL map in $n=3$ dimensions, we restrict the continued fraction digits of the endpoint in successive blocks. Large excursions in one block increase the denominator in~\eqref{eq:lamantin-stop-count} before the count starts in the next block. We also exclude directions passing too close to the finite vertices. The resulting set of centers has Hausdorff dimension $3$ and zero volume.

\paragraph{Initial positions and momenta.}
At each of these centers we prescribe a limiting momentum in a ball and solve the geodesic equations backwards from increasing terminal times. The map from the initial phase to the limiting position and momentum is H\"older continuous for every exponent less than one. This yields a set of initial phases of Hausdorff dimension $6$ and zero Liouville volume for a set of vacuum data of positive probability (cf.~\autoref{thm:lamantin-infinite-dimension}).

\subsection{Physical picture of spacelike singularities}

\paragraph{Kasner epochs and local dynamics.}
The Kasner solution~\cite{Kasner1921} describes anisotropic contraction with fixed exponents. Following the earlier investigations of Lifshitz and Khalatnikov~\cite{Lifshitz-Khalatnikov1963}, Belinski, Khalatnikov, and Lifshitz proposed a substantially more intricate picture. In spatial dimension $n=3$, they predicted that the evolution of a generic vacuum spacetime becomes approximately local near the singularity, with recurrent transitions between Kasner epochs~\cite{BKL:1970,BKL1982,Belinsky-Khalatnikov:1973}. The Bianchi IX or Mixmaster universe studied by Misner~\cite{Misner:1969} provides a spatially homogeneous model for these oscillations. The statistical and chaotic features of its transition dynamics were investigated by Chernoff and Barrow, Barrow, and Cornish and Levin~\cite{Chernoff-Barrow,Barrow-Chaos,Cornish-Levin}. We refer to Belinski and Henneaux~\cite{Belinski-Henneaux:2017}, Heinzle and Uggla~\cite{Heinzle-Uggla}, and Uggla~\cite{Uggla-2} for accounts of the physical picture and its mathematical challenges, and to~\cite{Luminet} for a discussion of spatially homogeneous cosmologies.

\paragraph{Cosmological billiards and the dimension of spacetime.}
The Hamiltonian description of the BKL limit identifies the evolution of logarithmic scale factors with a billiard motion confined by steep exponential potentials. For the spatially homogeneous Bianchi IX model, the description in terms of geodesic motion and reflections in hyperbolic space was developed by Chitre~\cite{Chitre:1972} and was subsequently presented by Misner~\cite{Misner:1994}. Free flight represents an approximate Kasner epoch, and a reflection represents a transition associated with a gravitational or symmetry wall. The description in Iwasawa variables elucidates the role of the off-diagonal degrees of freedom and of the matter fields~\cite{Damour-Henneaux-Nicolai,Damour-s,Damour-de-Buyl}. In vacuum, the dimension is decisive. Demaret, Henneaux, and Spindel~\cite{Demaret-Henneaux-Spindel} and Demaret et al.~\cite{Demaret-Hanquin} investigated the disappearance of indefinite Mixmaster oscillations in pure higher-dimensional gravity. In billiard terms, the finite-volume domain responsible for recurrent reflections in spatial dimensions $3\leq n\leq9$ gives way, for $n\geq10$, to an infinite-volume domain allowing escape into a Kasner regime. Damour, Henneaux, Julia, and Nicolai relate the change at spacetime dimension $n+1=11$ to the hyperbolicity of the associated Kac--Moody algebra~\cite{Damour-Henneaux-Julia-Nicolai}. The inclusion of dilatons and differential forms can change the wall system and restore chaotic behavior, as in certain supergravity and superstring models~\cite{Damour-Henneaux-Chaos,Damour-Henneaux,Henneaux-Julia}. Compactification can modify this conclusion under appropriate assumptions on the active modes~\cite{Wesley-Steinhardt-Turok}. For the relation to hidden symmetries and the relevant hyperbolic geometry, see especially Henneaux, Persson, and Spindel~\cite{Henneaux-Persson-Spindel}, together with~\cite{Damour-Kleinschmidt-Nicolai}. The dependence of the walls on the imposed symmetries is analyzed in~\cite{deBuyl-Pinardi-Schomblond}. The choice of time gauge and the statistical description of successive reflections are discussed in~\cite{Imponente-Montani,Damour-Lecian}. These results concern the structure and predictions of the limiting billiard. A uniform comparison with the full inhomogeneous field equations requires further estimates.

\paragraph{Nonoscillatory singularities and the role of matter.}
In a spatially homogeneous setting, the shear and matter solutions studied by Jacobs~\cite{Jacobs1968} and the quiescent picture advocated by Barrow~\cite{Barrow-Quiescent} illustrate that the approach to a singularity need not exhibit recurrent transitions. Belinski and Khalatnikov~\cite{Belinsky-Khalatnikov:1973} investigated the distinct effects of scalar and vector fields. By a consistent-potential analysis supported by numerical experiments, Berger~\cite{Berger-Scalar} explained how a minimally coupled scalar field can suppress Mixmaster transitions. In contracting scalar-field models with effective equation of state $p=w\rho$, Erickson et al.~\cite{Erickson-Wesley-Steinhardt-Turok} studied the suppression of oscillations for $w\geq1$ and the dominance of an isotropic contracting regime for $w>1$ in the models considered there. Numerical studies of ekpyrotic contraction by Garfinkle et al., Ijjas et al., and Cook et al.~\cite{Garfinkle-Lim-Pretorius-Steinhardt,Ijjas-Cook-Pretorius-Steinhardt-Davies,Cook-Glushchenko-Ijjas-Pretorius-Steinhardt} investigate the smoothing mechanism and its dependence on initial conditions. A solution can also approach a single anisotropic Kasner state. The absence of recurrent transitions can result from restrictions on the active walls, the dimension of spacetime, or the matter model, for distinct physical reasons.

\paragraph{Asymptotic locality and expansion-normalized formulations.}
An alternative formulation of the Einstein equations, using an orthonormal frame and expansion-normalized variables, places the homogeneous and inhomogeneous dynamics in a common dynamical-system framework~\cite{WainwrightEllis,Wainwright-Lim,Uggla-vanElst-Wainwright-Ellis}. The silent boundary of the normalized system provides a candidate asymptotic description in which spatially separated timelines evolve independently. Andersson, van Elst, Lim, and Uggla~\cite{Andersson-vanElst-Lim-Uggla} investigate asymptotic silence and locality in vacuum $G_2$ models. Heinzle, Uggla, and R\"ohr~\cite{Heinzle-Uggla-Rohr} study the associated billiard attractor under assumptions on the asymptotic behavior, while Uggla~\cite{Uggla-1} relates this approach to the Hamiltonian description. Asymptotic locality by itself does not select between indefinite oscillations and convergence to a single Kasner state. We must determine for which observers the wall dynamics describes the leading terms in the Einstein equations.

\paragraph{Numerical evidence for oscillatory and nonoscillatory regimes.}
Numerical studies in Gowdy symmetry by Berger and Moncrief and Berger and Garfinkle~\cite{BergerMoncrief:1993,Berger-Garfinkle-Gowdy,Berger-2} illustrate the velocity-dominated dynamics and the exceptional spatial structures that can develop. The simulations of Berger, Isenberg, and Weaver~\cite{Berger-Isenberg-Weaver} in $T^2$ symmetry provide evidence for repeated curvature and twist bounces, and the work of Berger and Moncrief~\cite{Berger-Moncrief-Signature,Berger-Moncrief-2} addresses local Mixmaster dynamics in $U(1)$ symmetry, including exact inhomogeneous examples obtained from homogeneous solutions. Algorithms adapted to the large separation of scales in Mixmaster dynamics were developed in~\cite{Berger-Garfinkle-Strasser,Berger-Garfinkle-Moncrief}. Beyond symmetry-reduced settings, Garfinkle developed a harmonic-coordinate numerical method and investigated the approach to a generic singularity, obtaining numerical evidence for both locality and oscillations~\cite{Garfinkle-Harmonic,Garfinkle:2004a}. See the survey~\cite{Berger}. To justify this picture up to the singularity, we need estimates uniform over arbitrarily many transitions.

\paragraph{Spikes and the limits of spatial uniformity.}
Near a spike, large spatial gradients can prevent a uniform approximation by local dynamics. Rendall and Weaver~\cite{Rendall-Weaver:2001} construct spiky Gowdy solutions. Explicit vacuum spike solutions, numerical comparisons, and recurring spike transitions are investigated in~\cite{Lim-2,Lim-Andersson-Garfinkle-Pretorius,Garfinkle-Pretorius,HeinzleUgglaLim:2012}. The effects of symmetry and matter on spike formation are further illustrated by electromagnetic spikes, non-orthogonally transitive vacuum spikes, stiff-fluid spikes, cylindrical spikes, and joint spike transitions~\cite{Nungesser-Lim,Lim-1,Coley-Gregoris-Lim,Gregoris-Lim-Coley,Lim-Moughal,Moughal-Lim,Lim-3}. Such spatially localized behavior is one reason for measuring the set of observers along whom the Kasner approximation remains valid.

\paragraph{Spacelike singularities in black hole interiors.}
The Schwarzschild interior approaches an anisotropic Kasner geometry at its spacelike singularity. In a different setting, the study of scalar deformations of asymptotically anti-de Sitter black holes by Frenkel et al.~\cite{Frenkel-Hartnoll-Kruthoff-Shi} illustrates the occurrence of Kasner asymptotics in the interior. These examples motivate a local formulation of the problem. The generic behavior of vacuum black hole interiors remains a separate question.

\subsection{Earlier mathematical results on spacelike singularities}

\paragraph{Two approaches to velocity-dominated singularities.}
Many rigorous results on spacelike singularities concern solutions that approach a single, possibly spatially varying Kasner state. In an asymptotically velocity-term-dominated (AVTD) regime, the terms involving spatial derivatives in the evolution equations become negligible relative to the terms retained in the velocity-dominated equations. There are two ways to study such a regime. One can prescribe asymptotic data at the singularity and construct solutions realizing those data. Alternatively, one can start with regular Cauchy data and determine the behavior of the solutions as they approach the singularity. We first review these problems in symmetry classes and then consider results which do not impose spatial symmetry.

\paragraph{Early results and Fuchsian constructions under symmetry restrictions.}
In their study of polarized Gowdy spacetimes, Isenberg and Moncrief~\cite{Isenberg-Moncrief} used energy estimates to establish AVTD behavior. Kichenassamy and Rendall~\cite{Kichenassamy-Rendall} subsequently used a Fuchsian formulation to construct analytic Gowdy solutions with prescribed singular asymptotics. Rendall~\cite{Rendall} extended the construction to nonanalytic data, and St\aa hl~\cite{Stahl} considered Gowdy spacetimes with other spatial topologies. Fuchsian constructions of vacuum spacetimes with $T^2$ or $U(1)$ symmetry were developed in~\cite{Isenberg-Kichenassamy,Isenberg-Moncrief-U1,ChoquetBruhat-Isenberg-Moncrief-U1,ChoquetBruhat-Isenberg}. General theories for second-order hyperbolic Fuchsian equations and for first-order symmetric hyperbolic Fuchsian systems, including systems in several space dimensions, were developed in~\cite{Beyer-LeFloch-Fuchsian,Ames-Beyer-Isenberg-LeFloch-Fuchsian}. Applications to the Einstein vacuum equations in $T^2$ symmetry were given in~\cite{Ames-Beyer-Isenberg-LeFloch-AVTD}. These Fuchsian constructions start from prescribed asymptotic data at the singularity. Establishing the stability of the resulting asymptotic behavior under perturbations of regular Cauchy data requires a separate analysis.

\paragraph{Evolution toward the singularity under symmetry restrictions.}
Within symmetry classes, one can also study the asymptotics and the inextendibility of maximal Cauchy developments arising from regular data. Chru\'sciel, Isenberg, and Moncrief~\cite{Chrusciel-Isenberg-Moncrief} studied strong cosmic censorship in polarized Gowdy symmetry. Ringstr\"om~\cite{Ringstrom-GowdyAsymptotics,Ringstrom-GowdySCC} established detailed results on the asymptotics of Gowdy spacetimes and proved strong cosmic censorship in the $T^3$-Gowdy class. The stability of AVTD behavior near Kasner solutions in polarized $T^2$ symmetry was established by Ames et al.~\cite{Ames-Beyer-Isenberg-Oliynyk}, and the corresponding stability problem in polarized $U(1)$ vacuum symmetry is addressed by Dong~\cite{Dong}. In these stability problems, the perturbations of the regular data are taken within the relevant symmetry class.

\paragraph{Construction of quiescent singularities without spatial symmetry.}
Andersson and Rendall~\cite{AnderssonRendall} constructed solutions to the Einstein--scalar field equations and the Einstein--stiff fluid equations with quiescent singularities, without imposing spatial symmetry. Damour, Henneaux, Rendall, and Weaver~\cite{Damour-Henneaux-Rendall-Weaver} constructed analytic solutions for a class of subcritical Einstein--matter systems, including the vacuum equations in spacetime dimensions $n+1\geq11$. In the subcritical regime, strict inequalities on the asymptotic data ensure that the gravitational and matter potential terms decay relative to the leading terms in the evolution. In the $(3+1)$-dimensional vacuum theory, the full system of gravitational walls has no open Kasner stability region. Nevertheless, by imposing suitable conditions on the asymptotic data, Klinger~\cite{Klinger}, Fournodavlos and Luk~\cite{Fournodavlos-Luk}, and Athanasiou and Fournodavlos~\cite{Athanasiou-Fournodavlos} constructed nonsymmetric vacuum spacetimes with Kasner-like singularities. The latter two constructions do not require analyticity, and the last is local in space.

\paragraph{Stability of Big Bang formation without spatial symmetry.}
The method of energy estimates in the direction of the singularity enables one to prove stability starting from regular initial data. Rodnianski and Speck~\cite{Rodnianski-Speck-Linear,Rodnianski-Speck-FLRW} developed linear estimates for the Einstein--scalar field equations and then proved nonlinear stability of Big Bang formation near flat FLRW solutions for the Einstein--scalar field and Einstein--stiff fluid systems. Speck~\cite{Speck-S3} treated perturbations of recollapsing FLRW solutions with spatial topology $\mathbb S^3$. Fajman and Urban~\cite{Fajman-Urban} established stable Big Bang formation for Einstein--scalar field data close to FLRW solutions with negative spatial curvature. Beyond the near-isotropic regime, Rodnianski and Speck~\cite{Rodnianski-Speck-Kasner} proved stability of anisotropic singularity formation near a class of higher-dimensional vacuum Kasner solutions. Fournodavlos, Rodnianski, and Speck~\cite{Fournodavlos-Rodnianski-Speck} subsequently established stability throughout the subcritical Kasner regime for the Einstein--scalar field equations, including the subcritical vacuum case. Localized stability results are developed in~\cite{Beyer-Oliynyk,Beyer-Oliynyk-Zheng,Zheng}. Thus, under the hypotheses of these theorems, the asymptotic regime persists for perturbations of regular data.

\paragraph{Other matter models and the geometry of the singularity.}
The effect of matter near a quiescent singularity can first be studied by solving the matter equations on a given spacetime. Beyer and Oliynyk~\cite{Beyer-Oliynyk-Fluids} analyzed the relativistic Euler equations on prescribed Kasner backgrounds. For the coupled Einstein--Euler--scalar field equations, they established nonlinear stability near FLRW when the squared sound speed lies strictly between $1/n$ and $1$~\cite{Beyer-Oliynyk-EulerScalar}. Fajman and Urban~\cite{Fajman-Urban-Vlasov} proved stable Big Bang formation for the Einstein--scalar field--Vlasov system without symmetry assumptions. Further stability results concern the Einstein--Maxwell--scalar field--Vlasov system and the ekpyrotic scalar regime~\cite{An-He-Shen,Beyer-Garfinkle-Isenberg-Oliynyk}. Related geometric work by Ringstr\"om concerns the description of silent anisotropic singularities, the formulation of initial data on singularities, and the analysis of wave equations on silent backgrounds~\cite{Ringstrom-2,Ringstrom-4,Ringstrom-3}.

\paragraph{Singularities in black hole interiors.}
Fournodavlos~\cite{Fournodavlos-Schwarzschild} constructed nonsymmetric vacuum spacetimes with Schwarzschild-type singularities by solving the equations backward from a pinched hypersurface. Alexakis and Fournodavlos~\cite{Alexakis-Fournodavlos} proved the persistence of a spacelike singularity with spatially varying Kasner asymptotics under polarized axisymmetric perturbations of Schwarzschild interior data. In the spatially homogeneous Einstein--Maxwell--Klein--Gordon model, Van de Moortel~\cite{VanDeMoortel-Collapse} constructed charged black hole interiors in which a spacelike singularity replaces the Cauchy horizon. Other results concern continuous extendibility across a portion of the Cauchy horizon in the dynamical vacuum Kerr interior~\cite{Dafermos-Luk} and strong cosmic censorship for the spherically symmetric Einstein--Maxwell--real scalar field system~\cite{Luk-Oh}. For the stability of the Kerr exterior, see~\cite{Klainerman-Szeftel,Hintz,Szeftel}.

\paragraph{Oscillatory dynamics in spatially homogeneous models.}
The BKL picture involves successive Kasner epochs and transitions. In spatially homogeneous models, the Einstein equations reduce to ordinary differential equations. Rendall~\cite{Rendall:1997} investigated global Mixmaster dynamics, and Ringstr\"om~\cite{Ringstrom-1} proved convergence toward the Bianchi IX attractor. Approaching this attractor does not by itself identify the sequence of Kasner transitions followed by a solution. B\'eguin~\cite{Beguin} constructed examples with aperiodic oscillations, and Liebscher, H\"arterich, Webster, and Georgi~\cite{Liebscher-Harterich-Webster-Georgi} studied solutions approaching appropriate heteroclinic chains. Reiterer and Trubowitz~\cite{Reiterer-Trubowitz} constructed Bianchi VIII and IX solutions following Kasner sequences that may approach the Taub points arbitrarily closely. Their positive-measure estimate applies to parameters of the approximate dynamics, not to the corresponding exact initial states. Liebscher, Rendall, and Tchapnda~\cite{Liebscher-Rendall-Tchapnda} also analyzed oscillatory singularities in homogeneous Einstein--Maxwell models with a magnetic field. Brehm~\cite{Brehm} proved convergence to the Mixmaster attractor and the formation of particle horizons for almost every initial state in the Bianchi VIII and IX models. B\'eguin and Dutilleul~\cite{Beguin-Dutilleul} went further by establishing the tracking of individual chains for a set of exact initial states of positive Lebesgue measure in the phase space. See also Ringstr\"om's survey~\cite{Ringstrom-BKL}.

\paragraph{Inhomogeneous transitions and the problem of repeated oscillations.}
Li~\cite{Li-1,Li-2} established BKL-type bounces for inhomogeneous solutions in surface-symmetric Einstein--Maxwell--scalar field models and in Gowdy vacuum spacetimes. These results describe transitions between Kasner regimes but still yield AVTD behavior at the singularity. They do not establish an indefinite succession of Kasner epochs. For related linear instability problems for Kasner solutions, see~\cite{Petersen}. In the oscillatory problem considered here, every transition changes the spatial derivatives entering the evolution during the next epoch. The estimates must consequently control an unbounded number of transitions for a single solution.

\paragraph{The size of the set of observers.}
In spatially inhomogeneous spacetimes the choice of the observer involves both an initial position and an initial momentum. For $4\leq n\leq 9$ we measure the fraction of these initial phases giving rise to infinitely many gravitational bounces. In dimension $3$, \autoref{thm:lamantin-infinite-dimension} gives the full Hausdorff dimension in the same phase space. The zero volume of the set constructed there concerns the two stopping conditions~\eqref{eq:lamantin-stops} and leaves open the volume of the set of all oscillating observers.

\part{The oscillatory fate of rolling observers}
\label{part:1}

\section{The \STabLe\ formalism}
\label{sec:stable}

\subsection{ADM formulation and time gauges}

\paragraph{ADM formulation.}

Given an initial data set for the Einstein equations, we study the geometry of the future boundary of its maximal globally hyperbolic development near the worldline of an observer approaching a cosmological singularity. We work primarily in the Gevrey class. Some arguments, in particular in spatial dimensions $n\geq 10$, also apply in Sobolev spaces.
We refer to~\autoref{subsec:intro-interpolate} for a detailed account of this part. We define the rolling regime and study how the succession of Kasner epochs and bounces leads to unbounded curvature in finite proper time. In~\autoref{part:2} we study existence and stability under the rolling conditions. In~\autoref{part:3} we estimate the fraction of observers for which these conditions persist.

We first introduce the standard Arnowitt–Deser–Misner (ADM) formulation, together with the \STabLe\ formulation proposed in this paper.
Let $\Mcal$ be an $n$-dimensional reference manifold with possibly empty boundary. Using the normal flow to identify spacelike hypersurfaces with subdomains $\Mcal_t$ of $\Mcal$, we write
\be
\Mcal^{(n+1)}= \bigcup_{t\in[t_0,\tmax)} \{t\} \times\Mcal_t.
\ee
We seek developments with decreasing spatial domains, namely
\be
\Mcal_{t'} \subseteq\Mcal_t, \qquad t_0\leq t\leq t'<\tmax.
\ee
In the sequel, the terminology flow refers to a time-dependent family of geometric fields on these domains.

In the ADM formalism, a choice of time function~$t$, increasing towards the future, is made and the Lorentzian metric~$g^{(n+1)}$ is described by the induced Riemannian metric~$g$, the lapse scalar~$\vL>0$, and the shift vector~$X$ on each time slice $\{t\} \times\Mcal_t$. We set $X=0$ throughout and leave the positive lapse $\vL$ arbitrary until the end of~\autoref{subsec:equations-hyperbolic}. The Lorentzian spacetime metric thus reads simply
\be
g^{(n+1)} =- \vL^2 dt^2 + g_{ij} dx^idx^j.
\ee
The vacuum Einstein equations give a second-order evolution equation for the spatial metric~$g$. Introducing the second fundamental form~$\vK$ of the leaves, we write this equation as a first-order system in time
\bel{Einstein-evol-ADM}
\del_t g =- 2 \vL \vK, \qquad
\del_t \vK = \vL\bigl( (\Tr_g\vK) \vK - 2 \vK\circ\vK + \Ric_g\bigr) - \nabla d\vL.
\ee
Here, the trace  $\Tr_g$ is taken with respect to~$g$, $\Ric_g$ denotes its Ricci curvature, and $\circ$~stands for the contraction using the inverse metric. In addition, \eqref{Einstein-evol-ADM} is coupled to the two (Hamiltonian, momentum) constraint equations
\bel{Einstein-constr-ADM}
R_g - |\vK|_g^2 + (\Tr_g\vK)^2 =0, \qquad
\dive_g\vK - d\Tr_g\vK =0,
\ee
where $R_g$ denotes the scalar curvature of $g$, and $\dive_g$ denotes the divergence operator.

\paragraph{Choice of time foliation.}

With zero shift the spatial coordinates are transported along the normals to the slices. For a time-independent reference frame~$\ehat$ on~$\Mcal$, we define the volume factor by
\bel{equa-notre-hache}
\hache\coloneqq d\vol_g/d\vol_{\ehat},
\ee
where $d\vol_{\ehat}=\ehat^{*1}\wedge\dots\wedge\ehat^{*n}$ is the volume form of the coframe~$\ehat^*$ dual to~$\ehat$.
Several choices of lapse are possible.
\bei

\item \emph{Mean curvature gauges.} In the constant mean curvature (CMC) gauge one prescribes $\Tr_g\vK$ as a function of time alone. The trace of~\eqref{Einstein-evol-ADM} and the Hamiltonian constraint give the elliptic equation $-\Delta_g\vL+|\vK|_g^2 \vL= \del_t(\Tr_g\vK)$. Another possibility, the \emph{billiard mean curvature} gauge, is to prescribe
\be
\del_t(\Tr_g\vK)= \hache|\vK|_g^2,
\ee
which leads to
\be
-\Delta_g\vL+|\vK|_g^2(\vL-\hache)=0,\qquad \vL= \hache\quad\text{on } \del\Mcal_t.
\ee
These elliptic choices require appropriate boundary data when the spatial boundary is nonempty, and, in \autoref{part:2}, would require spatial weights degenerating near the boundary.

\item \emph{Prescribed lapse.} The lapse can be prescribed as a positive function of time and space, independently of the evolving metric.

\item \emph{Billiard-time gauge.} An alternative is
\bel{billiard-time-gauge}
\vL= \hache,\qquad X=0,
\ee
so the spatial metric determines the lapse algebraically. This choice requires no boundary condition on the lapse and is preserved under restriction to a smaller spatial domain.
\eei
This last choice belongs to the class of \emph{densitized lapse gauges} used in hyperbolic reductions of the Einstein equations, going back to Choquet-Bruhat and Ruggeri~\cite{Choquet-Bruhat-Ruggeri}; see also Choquet-Bruhat and York~\cite{Choquet-Bruhat-York}, Friedrich~\cite{Friedrich}, and Anderson and York~\cite{Anderson-York}. It is also the time gauge used in the cosmological billiard description~\cite{Damour-Henneaux-Nicolai}.

In this gauge, $\sqrt{\det g}/\vL$ is the time-independent density of $d\vol_{\ehat}$ in the transported coordinates. We therefore obtain
\be
\Box_{g^{(n+1)}}t=-\frac{1}{\vL\sqrt{\det g}} \del_t\Big(\frac{\sqrt{\det g}}{\vL} \Big)=0
\qquad \text{(billiard-time gauge)} ,
\ee
implying that the time function is harmonic with respect to the spacetime metric. The hyperbolic structure used in the energy estimates, later in this paper, relies on a combination of the evolution and the constraint equations (cf.~\autoref{sec:energy}).

\begin{definition}\label{def:ADM-flow}
An \niceword{ADM flow} (without shift) on a manifold~$\Mcal$ with spatial domains $\Mcal_t\subseteq\Mcal$ is a map $[t_0,\tmax)\ni t\mapsto(\vL,g,\vK)(t)$ where, for each time $t\in[t_0,\tmax)$, $\vL>0$ is a positive scalar field, $g$ a Riemannian metric, and $\vK$ a symmetric two-tensor on~$\Mcal_t$. It obeys the \niceword{Einstein equations} if the evolution equations~\eqref{Einstein-evol-ADM} and the constraints~\eqref{Einstein-constr-ADM} hold at all times. It is in the \niceword{billiard-time gauge} with respect to some frame~$\ehat$ on~$\Mcal$ if the lapse is given by the volume factor $\vL=d\vol_g/d\vol_{\ehat}$.
\end{definition}

In an initial value problem, the data $g,\vK$ are initially prescribed on $\Mcal_{t_0}$ subject to~\eqref{Einstein-constr-ADM}. Our objective is to construct such Cauchy developments, satisfying the rolling conditions described later in~\autoref{subsec:truncated-pointwise-gevrey}. In our setup based on decreasing spatial domains, the lateral boundary is chosen to be spacelike, with all future-directed causal curves pointing outwards. The developments of interest will be associated with individual observers; cf.~\autoref{sec:development} below.

\subsection{The Iwasawa moving frame}

\paragraph{Kasner geometry and the volume-rescaled Weingarten map.}
The geometric quantity underlying the \STabLe\ formulation is the tensor density $\vK^\sharp\,d\vol_g$, where $\sharp$ raises one index with $g$. Relative to the fixed volume form in~\eqref{equa-notre-hache}, we represent it by the \niceword{volume-rescaled Weingarten map} $\hache\vK^\sharp$. Thus we have
\be
 \vK^\sharp\,d\vol_g=(\hache\vK^\sharp)\,d\vol_{\ehat},\qquad \Tr(\hache\vK^\sharp)=\hache\Tr_g\vK.
\ee
The trace is the total metric velocity $\vbtot$ introduced below. The evolution of the volume form cancels the mean curvature term in the evolution of $\vK^\sharp$ (see the proof of~\autoref{prop:Kasner-symmetry-era} below).

During a Kasner epoch, the components of the spatial metric in a fixed coframe vary approximately as powers of the proper time to the singularity. For an exact Kasner metric, the exponents are the eigenvalues of the mean-curvature-normalized Weingarten map $\vK^\sharp/(\Tr_g\vK)=\hache\vK^\sharp/\vbtot$, which has unit trace. Its eigenvectors define a \emph{Kasner frame}. Their lack of uniqueness when eigenvalues coincide makes the evolution of this frame difficult to control. In our description, a symmetry bounce exchanges two Kasner directions and a gravitational bounce changes the reference exponents.

In spatial coordinates transported by the normal flow, we consider the limit
\bel{kappa-crush-tensor-limit}
\kappa=\lim_{t\to+\infty}\vK^\sharp\,d\vol_g,
\ee
whenever it exists.
The limiting frame mentioned in the abstract is the unnormalized Iwasawa frame defined below. Its convergence gives no limit by itself for the components of $\vK^\sharp\,d\vol_g$ in this frame. In dimensions $3\leq n\leq9$, the trace $\Tr(\hache\vK^\sharp)(t,x_*)=\vbtot(t,x_*)$ tends to zero by~\autoref{cor---inf-grav-boun} below, so any limit in~\eqref{kappa-crush-tensor-limit} is trace-free. For a broader discussion of the geometric hierarchy near Lorentzian singularities, we refer the reader to~\cite{LeFlochLeFloch-hierarchy-BKL}.

\paragraph{Construction of the Iwasawa frame.}

To avoid choosing eigenvectors, we use the \emph{Iwasawa frame} employed by Damour, Henneaux, and Nicolai in their description of cosmological billiards~\cite{Damour-Henneaux-Nicolai}. We fix a reference frame $\ehat$ on the manifold $\Mcal$ and restrict it to the successive spatial domains $\Mcal_t$. At each time $t$, we orthogonalize this frame with respect to the metric $g$ (at each point) and obtain the Iwasawa frame, denoted by $\ve$. The Gram--Schmidt procedure uses the reference vectors in their prescribed order. Since this order matters, we write sums over repeated frame indices explicitly.

\begin{definition}\label{def:Iwasawa}
Given a Riemannian manifold $(\Mcal,g)$ and a reference frame $\ehat$ on $\Mcal$, the \niceword{Iwasawa moving frame} $\ve$ is uniquely characterized by the following two conditions:
\be
\aligned
& \text{Hierarchy property:}
& \ve_j-\ehat_j & \in \Span\{\ehat_1,\dots,\ehat_{j-1} \}, \qquad && 1\leq j\leq n,\\
& \text{Orthogonality property:}
& g(\ve_i,\ve_j)&=0, \qquad && 1\leq i\neq j\leq n.
\endaligned
\ee
In particular, $\ve_1= \ehat_1$ and $\ve_2=-\frac{g(\ehat_1,\ehat_2)}{g(\ehat_1,\ehat_1)} \ehat_1+ \ehat_2$, while the dual coframe, defined by $\ve^{*i}(\ve_j)= \delta^i_j$, satisfies
\be
\ve^{*n}= \ehat^{*n}, \qquad
\ve^{*i}-\ehat^{*i} \in\Span\{\ehat^{*i+1},\dots,\ehat^{*n} \}.
\ee
\end{definition}

For every $1\leq k\leq n$ the triangular structure of the Iwasawa frame gives
\be
\Span\{\ve_1,\dots,\ve_k\}= \Span\{\ehat_1,\dots,\ehat_k\},
\qquad
\ve_1\wedge\dots\wedge\ve_k= \ehat_1\wedge\dots\wedge\ehat_k.
\ee
Combining these identities with the orthogonality property, we obtain
\bel{detgehat}
\det\bigl(g(\ehat_i,\ehat_j)_{1\leq i,j\leq k} \bigr)
= \prod_{i=1}^k g(\ve_i,\ve_i).
\ee
Thus the successive principal minors of the metric in the reference frame determine the diagonal metric components in the Iwasawa frame. This observation motivates our choice of metric variables in the next section.

\subsection{Choice of dynamical variables}

\paragraph{The \STabLe\ flow.}

The ADM formulation of the Einstein equations involves tensors, and especially the metric, whose components are expected to feature an \emph{asymptotic hierarchy} near the cosmological singularity, provided we work in components in the Iwasawa frame~$\ve$ defined earlier. We work with the \emph{suitably normalized} variables $(\vS_i{}^j,\vT^i{}_{jk},\va^i,\vb^i,\vL,\ve_i)$ defined as follows. In the formulas below we take the components of $\vK$ in this frame.
\bei\setlength{\itemsep}{0pt}
\item The shear scalars are $\vS_i{}^j=2\hache\vK_i{}^j$ for $i<j$.

\item The torsion scalars $\vT^i{}_{jk}$ are components of commutators of the frame~$\ve$.

\item The metric exponents~$\va^i$ appear as components $g(\ve_i,\ve_i) \eqqcolon e^{-2 \va^i}$.

\item The metric velocities are $\vb^i=\hache\vK_i{}^i$ (no sum over $i$).

\item The lapse $\vL$ appears as the time component $g^{(n+1)}(\del_t,\del_t) \eqqcolon - \vL^2$.

\item The frame vectors~$\ve_i$ are defined in~\autoref{def:Iwasawa} above.
\eei
We also introduce the traces
\be
\vatot = \smallsum_i \va^i, \qquad \vbtot = \smallsum_i \vb^i=\hache\Tr_g\vK.
\ee
The heuristic behind this notation is that at the singularity
\be
\aligned
\vS_i{}^j, \vT^i{}_{jk}, \ve_i & = \Obig(1), \quad
& \va^i & = \Obig(t^{1/2}) \to +\infty,
\\
\vL & = e^{-\vatot} , \quad
& \vb^i & = \Obig(t^{-1/2}) \to 0, \qquad
\text{(rough heuristic, billiard time)} ,
\endaligned
\ee
which will turn out to be \emph{only partially} true. Indeed, we are going to progressively \emph{refine this heuristic} while we organize the expansion of the Einstein equations in the proposed \STabLe\ variables and set up appropriate norms later on. Observe that the shear and torsion scalars are first-order time and space derivatives of the frame, and appear as coefficients of potential terms in the Einstein equations (cf.~\autoref{sec:equations}). We may regard the metric exponents and velocities as our main variables, with $\va$ describing a position in a ``billiard'', and $\vb$~its normalized time derivative; their leading-order dynamics is analyzed in~\autoref{sec:squeezing-dominant} below.

\begin{definition}\label{def:stable-flow}
  On a manifold~$\Mcal$, a \niceword{\STabLe\ data set} is a tuple $(\vS_i{}^j,\vT^i{}_{jk},\va^i,\vb^i,\vL,\ve_i)$ of scalar fields and vector fields~$\ve_i$ on~$\Mcal$ such that
\bel{stable-data-conditions}
\aligned
  & \vS_i{}^j =0, \qquad && 1\leq j\leq i\leq n, \\
  & [\ve_j, \ve_k] = \smallsum_i \vT^i{}_{jk} \ve_i, \qquad && 1\leq j,k\leq n, \\
  & \ve_i \text{ is a frame,} \\
  & \vL > 0.
\endaligned
\ee
  A \niceword{\STabLe\ flow} on a manifold~$\Mcal$ is a map $t\mapsto(\vS_i{}^j,\vT^i{}_{jk},\va^i,\vb^i,\vL,\ve_i)$ satisfying~\eqref{stable-data-conditions} on $\Mcal_t$ at each time~$t$.
A reference frame~$\ehat$ being given, such a data set or a flow is said to be \niceword{$\ehat$-compatible} if the triangularity condition in~\autoref{def:Iwasawa} is satisfied, namely
\be
  \ve_j - \ehat_j \in \Span\bigl\{\ehat_1,\dots,\ehat_{j-1} \bigr\}, \qquad 1\leq j\leq n.
\ee
\end{definition}

\paragraph{From ADM to \STabLe\ descriptions and back.}

We now express the ADM and \STabLe\ variables in terms of one another for a fixed reference frame.

\Needspace{4\baselineskip}
\begin{definition}\label{def:stable-ADM}
1. Given an ADM flow $t\mapsto(\vL,g,\vK)$, and a reference frame~$\ehat$ on~$\Mcal$, its \niceword{associated \STabLe\ flow} is given by taking $\ve$ to be the Iwasawa frame defined by~\autoref{def:Iwasawa} and $\ve^*$~its coframe, $\vL$~to be the lapse in the ADM flow, and
\bel{STab-expr}
\aligned
  \vS_i{}^j & = \delta_{i<j} 2 (\vol_{\ehat}^{-1} \vol_g) \vK_i{}^j = \delta_{i<j} e^{2 \va^j-2 \va^i} \ve^{*i}\bigl(e^{- \vatot} \vL^{-1}\del_t\ve_j\bigr),
  \\
  \vT^i{}_{jk} & = \ve^{*i} \bigl([\ve_j,\ve_k]\bigr),
  \\
  \va^i & =- \frac{1}{2} \log\bigl(g(\ve_i,\ve_i) \bigr),
  \\
  \vb^i & =(\vol_{\ehat}^{-1} \vol_g) \vK_i{}^i = \Nbf(\va^i),
\endaligned
\ee
  where $[\,\ ]$ denotes the Lie bracket of two vector fields and $\Nbf$ is the proper time derivative $\vL^{-1} \del_t$ normalized by the volume form, with
\be
  \Nbf =e^{- \vatot} \vL^{-1} \del_t, \qquad e^{- \vatot} =e^{- \sum_i \va^i} = \vol_{\ehat}^{-1} \vol_g.
\ee
The identities involving time derivatives in~\eqref{STab-expr} hold when the ADM metric evolution equation is satisfied.

\vskip.2cm
  2. Conversely, given a \STabLe\ flow satisfying~\eqref{stable-data-conditions}, its \niceword{associated ADM flow} consists of the scalar field~$\vL$ together with the tensors $g,\vK$ defined explicitly by
\bel{gK-expr}
\aligned
  g & = \sum_i e^{-2 \va^i} \ve^{*i} \otimes \ve^{*i}, \\
  \vK & = \sum_i e^{\vatot-2 \va^i} \vb^i \ve^{*i} \otimes \ve^{*i} + \frac{1}{2} \sum_{i<j} e^{\vatot-2 \va^j} \vS_i{}^j (\ve^{*i} \otimes \ve^{*j} + \ve^{*j} \otimes \ve^{*i}).
\endaligned
\ee

\vskip.2cm

3. A \niceword{\STabLe\ Einstein flow} is a \STabLe\ flow whose associated ADM flow satisfies~\eqref{Einstein-evol-ADM}--\eqref{Einstein-constr-ADM}. For an $\ehat$-compatible flow the billiard-time gauge~\eqref{billiard-time-gauge} is equivalent to $\vL=e^{-\vatot}$.
\end{definition}

For a fixed reference frame the two constructions are inverse to each other on $\ehat$-compatible flows. Indeed, the triangularity and orthogonality conditions recover $\ve$ from the metric in~\eqref{gK-expr}. Its diagonal entries in this frame determine $\va$, and the diagonal and off-diagonal entries of $\vK$ recover $\vb$ and $\vS$ by~\eqref{STab-expr}. The commutators determine $\vT$. The choice of lapse is independent of this change of variables.

\paragraph{Choosing the reference frame.}

At a fixed spatial point, suppose $\va^1\leq\cdots\leq\va^n$ at late times and $\ve$ converges to a nondegenerate frame. We compare~\eqref{detgehat} with the corresponding determinant for another fixed frame. Write the first $k$ vectors of that frame as columns in the basis $\ve$. By the Cauchy--Binet formula, the ratio of the new determinant to~\eqref{detgehat} is the sum of the squares of the minors of order $k$, with weights $\exp\bigl(-2\sum_{j=1}^k(\va^{i_j}-\va^j)\bigr)$ for indices $i_1<\cdots<i_k$. Each weight is at most one, and the leading minor has weight one. Thus all these ratios stay bounded above and away from zero if the leading minors of the limiting change of frame are nonzero. This condition holds on an open dense set of frames at the point.

\section{The \STabLe\ formulation of the Einstein equations}
\label{sec:equations}

\subsection{Hierarchy and differential order}

\paragraph{Wall brackets.}

We write the vacuum Einstein equations in the \STabLe{} variables and organize their terms by wall brackets and differential order. We first separate the terms according to their exponential factors and then according to the number of spatial derivatives. Both decompositions hold for an arbitrary positive lapse. The explicit formulas are collected in~\autoref{sec:explicit-equations}. We give a more detailed account of the \STabLe\ hierarchy in~\cite{LeFlochLeFloch-stable-BKL}.
In the Iwasawa frame the metric, its inverse and the volume factor give rise to \emph{exponential factors} $e^{-2z\cdot\va}$ in~\eqref{Einstein-evol-ADM}. We keep the ratio $\vL/\hache$ and its spatial derivatives in the coefficients.

We now set up notation for the factors that appear in the equations, as stated next in~\autoref{subsec:equations-dominant}.
The vicinity of a crushing singularity corresponds to a limit where the volume form degenerates, namely the sum of exponents $\vatot = \smallsum_i \va^i$ is large.
As will be clear once we have the Einstein equations at hand, the regime of interest features the following \emph{hierarchy}.
\bei

\item $\va^1 \ll \va^2 \ll \dots \ll \va^n$, that is, $e^{-2 \va^1} \gg e^{-2 \va^2} \gg\dots\gg e^{-2 \va^n}$, which orders the squared lengths of the Iwasawa frame vectors, and

\item $\va^{n-1}+ \va^n\ll \va^1+ \vatot$, which arises from gravitational interactions and, specifically, from torsion effects in the spatial curvature.
\eei
This implies smallness of some exponential factors appearing in the Einstein equations, which we dub \emph{wall brackets}.
In the following definition, observe the restriction $i\neq j$ in the gravitational brackets, and $i<j$ in the symmetry brackets;
this ensures that the bracket notation only refers to quantities that are \emph{small} in the regime of interest. The following~\autoref{def:wall-bracket} below defines the brackets, and~\autoref{def:broord} below the notion of bracket order.

\begin{definition}\label{def:wall-bracket}
The \niceword{wall brackets} of a \STabLe\ flow are the gravitational wall brackets
\bse\label{wall-brackets}
\be
 \wtot{i}{} \coloneqq e^{2 \,\va^i-2 \,\vatot}, \quad 1\leq i\leq n,\qquad \wtot{i,j}{k} \coloneqq e^{2 \,\va^i+2 \,\va^j-2 \va^k-2 \,\vatot}, \quad 1\leq i,j,k\leq n, \quad i\neq j,
\ee
and the symmetry wall brackets
\be
\wt{i}{j} \coloneqq e^{2 \,\va^i-2 \,\va^j}, \quad 1\leq i < j\leq n.
\ee
\ese
Among these, the $n$ \niceword{dominant wall brackets} are
\be
\wtot{n-1,n}{1}, \qquad \wt{A-1}{A}, \qquad 2 \leq A\leq n,
\ee
while the others are called \niceword{subdominant wall brackets}.
\end{definition}

\begin{lemma}[Factorization of the subdominant wall brackets]\label{lem:subdom-brack}
Subdominant wall brackets are products of positive integer powers of at least two dominant wall brackets.  In particular, $\wtot{n}{}$ is the product of $n-1$ distinct dominant wall brackets while $\wtot{i}{}$ for $1\leq i<n$ is the product of positive integer powers of all $n$ dominant wall brackets.
\end{lemma}

\begin{proof}
\bse
The subdominant symmetry brackets are products of $j-i\geq2$ distinct dominant brackets
\be
\wt{i}{j} = \prod_{i+1\leq k\leq j} \wt{k-1}{k}, \qquad 1\leq i < j \leq n.
\ee
Each gravitational bracket is the product of the dominant gravitational bracket and symmetry brackets. In the following two identities we omit symmetry factors with equal indices.
\be
\aligned
\wtot{i,j}{k} & = \wtot{n-1,n}{1} \wt{\min(i,j)}{n-1} \wt{\max(i,j)}{n} \wt{1}{k}, \quad 1\leq i, j, k\leq n, \quad i\neq j, \\[.1cm]
\wtot{i}{} & = \wtot{n-1,n}{1} \wt{1}{n-1} \wt{i}{n}, \qquad 1\leq i\leq n.
\endaligned
\ee
Omitted factors do not contribute to the bracket order. In all cases except the dominant gravitational wall bracket itself, there is at least one symmetry bracket in the decomposition, hence two or more brackets in total.
\ese
\end{proof}

\begin{definition}\label{def:broord}
The \niceword{bracket order} $\bro\bigl(\wt{\dots}{\dots} \bigr)$ of a bracket $\wt{\dots}{\dots}$, is the number of \emph{distinct dominant} wall brackets in its decomposition. The definition extends to a product of brackets by counting distinct dominant factors, with $\bro(1)=0$.
\end{definition}

\paragraph{Differential order.}

For now, we set up notation for the various dominant and subdominant terms to be neglected, keeping track of the number of derivatives.
In the definition below, we write $\Lcal_{\ve_i}$ for the Lie derivative, which acts on scalar fields as the derivative~$\ve_i$ and on vector fields as the commutator. The following notions will be useful.

\begin{definition}\label{def:difford-1}
The \niceword{normalized lapse} is $\tL\coloneqq\vL e^{\vatot}$. The \niceword{basic variables} are the scalar fields $\vS_i{}^j,\vT^i{}_{jk},\va^i,\vb^i$, the frame and coframe vectors $\ve_i,\ve^{*i}$ and their components in the reference frame. When counting derivatives one also includes $\tL^{\pm1}$ and $\log\tL$.
\end{definition}

Thus $\Nbf=\tL^{-1}\del_t$. We keep $\tL$ in the evolution equations to distinguish the terms due to the choice of time from those determined by the spatial geometry.

\Needspace{4\baselineskip}
\begin{definition}\label{def:difford-2}
The \niceword{differential order} of a basic variable~$f$, denoted as $\ord(f)$, or one of its $\ve$-frame derivatives (of any order) is defined by
\bel{eq:basic-differential-orders}
\aligned
  \ord(\vS_i{}^j) & = \ord(\vT^i{}_{jk}) = \ord(\vb^i) =1, \\
   \ord(\va^i) & = \ord(\tL^{\pm1})= \ord(\log\tL) = \ord(\ve_i) = \ord(\ve^{*i}) =0, \\
  \ord(\Lcal_{\ve_i}(f)) & =1 + \ord(f).
\endaligned
\ee
\end{definition}

The coefficients in the following finite linear combinations are constants, independent of the dynamical variables and of spacetime. Their regularity and dependence on the number of derivatives will be specified as needed in the higher-order analysis.

\begin{definition}\label{def:difford-3}
  A monomial $\pi$ in the basic variables and their spatial derivatives has a \niceword{total differential order} $\ord(\pi)$ given as the sum of differential orders of the factors.
\bei

\item For integers $p,m,l_1,l_2 \geq 0$, the notation $\term^p_{m;[l_1,l_2]}$ is used for a \emph{finite linear combination with constant coefficients} of terms, each consisting of a product of wall brackets of order at least~$p$ in the sense of~\autoref{def:broord}, multiplied by a monomial~$\pi$ with $\ord(\pi) \leq m$ in which every factor has differential order between $l_1$ and~$l_2$ inclusive.

\item The short-hand $\term^p_{m;l} = \term^p_{m;[1,l]}$ is used when the variables $\tL^{\pm1},\log\tL,\va^i,\ve_i,\ve^{*i}$ of order zero do not appear directly as factors and the maximum differential order of factors is bounded by~$l$.

\item The short-hand $\term^p_m = \term^p_{m;m}$  is used when no separate upper bound on the order of individual factors is imposed beyond the bound on total order.
\eei
\end{definition}

In the notation of~\autoref{def:difford-3}, possible coordinate indices are suppressed.
Occasionally, we find it convenient to call \niceword{subdominant} a term $\term^p_m$ with $p\geq 2$ and unspecified~$m$.
The following observation is immediate by the definitions and the chain rule. We write $\subseteq$ to indicate that every expression obtained by the operation on the left belongs to the class on the right. The notion will be refined in~\autoref{subsec:Gevrey-calculus}.

\begin{lemma}[Calculus of differential and bracket orders]\label{lem:calculus-difford}
  For $p,m,l_1,l,p',m',l_1',l'\geq 0$ and $1\leq i\leq n$ one has
  \be
\aligned
  \Lcal_{\ve_i}(\term^p_m) & \subseteq \term^p_{m+1}, &
  \term^p_m \term^{p'}_{m'} & \subseteq \term^{\max(p,p')}_{m+m'},
  \\
  \Lcal_{\ve_i}(\term^p_{m;l}) & \subseteq \term^p_{m+1;l+1}, &
  \term^p_{m;l} \term^{p'}_{m';l'} & \subseteq \term^{\max(p,p')}_{m+m';\max(l,l')},
  \\
  \Lcal_{\ve_i}(\term^p_{m;[l_1,l]}) & \subseteq \term^p_{m+1;[\min(l_1,1),l+1]},
  \qquad &
  \term^p_{m;[l_1,l]} \term^{p'}_{m';[l_1',l']} & \subseteq \term^{\max(p,p')}_{m+m';[\min(l_1,l_1'),\max(l,l')]}.
\endaligned
  \ee
\end{lemma}

\subsection{Hierarchical form of the vacuum Einstein equation}
\label{subsec:equations-dominant}

\paragraph{Dominant--subdominant decomposition.}

We use the change of variables~\eqref{STab-expr}--\eqref{gK-expr} in the ADM equations~\eqref{Einstein-evol-ADM}--\eqref{Einstein-constr-ADM}. For each constraint or evolution operator we write
\be
 \Yscr=\Yscr_{\dom}+\Yscr_{\sub},\qquad
 \Yscr\in\{\Iscr,\Cscr,\Hscr,\Jscr,\Sscr,\Tscr,\Ascr,\Bscr,\Escr\}.
\ee
We specify the \niceword{dominant part} below. The \niceword{subdominant part} belongs to $\term^2_2$, or to $\term^2_1$ for the frame. We use this decomposition for the pointwise estimates and the one in~\autoref{subsec:equations-hyperbolic} for the energy estimates. The lapse is a free positive function at this stage.

\begin{theorem}[Einstein equations in \STabLe\ variables for a general lapse]\label{thm:stable-equations}
Fix a reference frame $\ehat$ on $\Mcal$, decreasing domains $\Mcal_t$, a positive lapse $\vL(t,x)$ and zero shift. Consider $(\vS,\vT,\va,\vb,\vL,\ve)$ with $\ve$ a frame and $\vS_i{}^j=0$ for $i\geq j$. These fields form an $\ehat$-compatible \STabLe\ Einstein flow in the sense of~\autoref{def:stable-ADM} if and only if the following equations hold, with the operators of~\autoref{sec:explicit-equations} including the corrections in \emph{Operators for a general lapse}.
\bei
\item The constraints are $\Iscr_i^j=0$, $\Cscr_{jk}=0$, $\Hscr=0$ and $\Jscr_i=0$.
\item The evolution equations are $\Sscr_i{}^j=0$, $\Tscr^i{}_{jk}=0$, $\Ascr^i=0$, $\Bscr^i=0$ and $\Escr_j=0$.
\eei
If the lateral boundary is spacelike and all future causal directions point outwards there, the evolution equations propagate the constraints from the initial slice.
\end{theorem}

\begin{proof}
\noindent{\bf 1.} \emph{Metric and frame.}
The Iwasawa constraint gives $\hache=e^{-\vatot}$. Write $M^i{}_j\coloneqq\wt{i}{j}\vS_i{}^j$ for $i<j$ and $M^i{}_j=0$ otherwise. By triangularity, differentiation of $g(\ve_i,\ve_j)=\delta_{ij}e^{-2\va^j}$ shows that $\del_t g=-2\vL\vK$ is equivalent to
\bse
\bel{eq:ST-general-frame}
 \Nbf(\va^j)=\vb^j,\qquad
 \del_t\ve_j=\tL\sum_i M^i{}_j\ve_i .
\ee
In differentiating $[\ve_j,\ve_k]$ we must therefore differentiate $\tL$ as well. In the equation for $\Nbf(\vT^i{}_{jk})$ the spatial derivatives of the frame coefficients occur as
$\tL^{-1}\bigl(\ve_j(\tL M^i{}_k)-\ve_k(\tL M^i{}_j)\bigr)$.
This gives the torsion equation of~\eqref{exact-evol-1} with the indicated correction for a general lapse.

\vskip.2cm
\noindent{\bf 2.} \emph{Velocity and shear.}
In transported coordinates, raising one index of the second equation in~\eqref{Einstein-evol-ADM} cancels the quadratic term. Since $\del_t\hache=-\vL\hache\Tr_g\vK$, multiplication by the volume factor cancels the trace term and gives
\bel{eq:ST-general-weingarten}
 \Nbf(\hache\vK^\sharp)=
 \hache^2\bigl(\Ric_g^\sharp-\vL^{-1}(\nabla d\vL)^\sharp\bigr).
\ee
In the moving frame we add the commutator $[\hache\vK^\sharp,M]$ to the right-hand side. By~\eqref{gK-expr} the $i$-th diagonal entry of $\hache\vK^\sharp$ is $\vb^i$, and the entry with indices $(j,i)$ is $\vS_i{}^j/2$ for $i<j$. They determine the tensor by symmetry with respect to $g$. Using the Koszul formula with $[\ve_j,\ve_k]=\sum_i\vT^i{}_{jk}\ve_i$ gives the curvature and constraint terms in~\autoref{sec:explicit-equations}. The difference $\vL^{-1}\nabla d\vL-\hache^{-1}\nabla d\hache$ gives exactly the two corrections to the velocity and shear operators there. These computations are reversible.

\vskip.2cm
\noindent{\bf 3.} \emph{Propagation of the constraints.}
Equation~\eqref{eq:ST-general-frame} preserves triangularity and the unit diagonal by induction on $j$. Adding the torsion equations with $j,k$ interchanged gives $\Nbf(\vT^i{}_{jk}+\vT^i{}_{kj})=-\sum_h M^i{}_h(\vT^h{}_{jk}+\vT^h{}_{kj})$. Thus antisymmetry persists. Differentiating~\eqref{Cscr}, the terms containing spatial derivatives of $\tL M$ cancel by the torsion equation, so we obtain
\bel{eq:ST-general-defect}
 \del_t\Cscr_{jk}=\tL\sum_i\bigl(M^i{}_j\Cscr_{ik}+M^i{}_k\Cscr_{ji}\bigr).
\ee
\ese
Thus the commutator constraint persists. The reconstructed fields obey the ADM evolution equations, and the contracted Bianchi identities give the homogeneous system for the Hamiltonian and momentum defects derived in~\autoref{sec:constraint-propagation} for arbitrary $\vL>0$. Its energy inequality on the decreasing domains propagates zero initial defects.
\end{proof}

\paragraph{Full set of constraint equations.}

We present the four sets of constraints in increasing order of complexity. Our choice of frame is characterized by the conditions in~\autoref{def:Iwasawa}, therefore the following \niceword{frame constraint operator} vanishes:
\bel{Iscr}
\Iscr_i^j = \delta_{i\leq j} \ehat^{*j}(\ve_i) - \delta_i^j.
\ee
Observe that the operator vanishes identically for $i>j$, making the constraint trivial. On the other hand, the torsion scalars~$\vT^i{}_{jk}$ are defined by the vanishing of the vector-valued \niceword{commutator constraint operator}
\bel{Cscr}
\Cscr_{jk} =[\ve_j,\ve_k] - \smallsum_i \vT^i{}_{jk} \ve_i, \qquad  1\leq j, k\leq n.
\ee
Observe that this operator is \emph{antisymmetric} in~$j,k$. Both sets of constraints are exact, requiring no decomposition into dominant and subdominant contributions.

The \niceword{Hamiltonian constraint} states the vanishing of $\Hscr = \Hscr_{\dom} + \term^2_2$, where
\bse\label{Hdom-all}
\bel{Hdom}
\Hscr_{\dom} \coloneqq - (\vbtot)^2 + \smallsum_i (\vb^i)^2 + 2 \, \Ucal_{\dom},
\ee
in terms of the total metric velocity $\vbtot= \smallsum_i\vb^i$ and the \niceword{dominant potential}
\bel{Udom}
\Ucal_{\dom} = \tfrac{1}{4} \wtot{n-1,n}{1} (\vT^1{}_{(n-1)n})^2 + \tfrac{1}{4} \smallsum_j \delta_{j\geq 2} \wt{j-1}{j} (\vS_{j-1}{}^j)^2.
\ee
\ese
This potential features precisely the $n$ dominant wall brackets of~\autoref{def:wall-bracket}. It also drives the dominant part of the evolution of~$\va$ given in~\eqref{Adom-Bdom} below, analyzed in~\autoref{sec:squeezing-dominant}. Finally, the \niceword{momentum constraint} states the vanishing of $\Jscr_i= \Jscr_{\dom,i}+ \term^2_2$ where
\bel{Jdom}
\aligned
\Jscr_{\dom,i} & \coloneqq 2 \ve_i(\vb^i- \vbtot)
- 2 \vbtot\ve_i(\vatot)
+ 2 \smallsum_j \vb^j \ve_i(\va^j)
+ 2 \smallsum_j (\vb^i - \vb^j) \vT^j{}_{ji}
\\
& \quad + \smallsum_j \bigl(\ve_j(\vS_i{}^j) + \vT_j\vS_i{}^j \bigr)
- \smallsum_{j<k} \vT^j{}_{ki} \vS_j{}^k \\
& \quad + \delta_{i\geq 2} \wt{i-1}{i} \bigl( \ve_{i-1}(\vS_{i-1}{}^i) + \vT_{i-1} \vS_{i-1}{}^i + 2 \ve_{i-1}(\va^{i-1}- \va^i) \vS_{i-1}{}^i \bigr) \\
& \quad
- \smallsum_k \delta_{k\geq 2} \wt{k-1}{k} \vT^k{}_{(k-1)i} \vS_{k-1}{}^k.
\endaligned
\ee

\paragraph{Evolution equations.}

The time derivatives below are taken with $\Nbf=\tL^{-1}\del_t$. In the shear and torsion equations the factors $\tL$ inside the spatial derivatives are essential for a spatially varying normalized lapse.
The time derivative of the frame is given by off-diagonal components of~$\vK$, namely the shear scalars.  The frame transport equation thus states the vanishing of $\Escr_j = \Escr_{\dom,j}+ \smallsum_i\delta_{i\leq j-2} \term^2_1\ve_i$ with
\bel{Edom}
\Escr_{\dom,j} \coloneqq \Nbf(\ve_j) - \delta_{j\geq 2} \wt{j-1}{j} \vS_{j-1}{}^j \ve_{j-1}.
\ee
On the other hand, the evolution operators for $\va^i$ and~$\vb^i$ are $\Ascr^i= \Ascr_{\dom}^i$ and $\Bscr^i= \Bscr_{\dom}^i+ \term^2_2$ with
\bel{Adom-Bdom}
\Ascr_{\dom}^i = \Nbf(\va^i) - \vb^i,
\qquad
\Bscr_{\dom}^i \coloneqq \Nbf(\vb^i) + \frac{\del\Ucal_{\dom}}{\del\va_i},
\ee
with $\va_i = \va^i - \vatot$ and the dominant potential $\Ucal_{\dom}$ given in~\eqref{Udom} above.
It is useful to express in terms of these lowered components the wall brackets appearing in the potential as
\be
\wtot{j,k}{i} =e^{2 \va^j+2 \va^k-2 \va^i-2 \vatot} =e^{2 \va_j+2 \va_k-2 \va_i}, \qquad
\wt{i}{j} =e^{2 \va^i-2 \va^j} =e^{2 \va_i-2 \va_j}.
\ee
These equations are analyzed in~\autoref{sec:squeezing-dominant}.

Shear scalars evolve according to the operator $\Sscr_i{}^j = \Sscr^{\dom}_i{}^j+ \term^2_2$ with
\bel{Sdom}
\aligned
\Sscr^{\dom}_i{}^j
& \coloneqq \Nbf(\vS_i{}^j)
- \delta_{i\geq 2} \wt{i-1}{i} \vS_{i-1}{}^i \vS_{i-1}{}^j
+ \delta_{j\leq n-1} \wt{j}{j+1} \vS_i{}^{j+1} \vS_j{}^{j+1}
\\
& \quad\,
+ \wtot{n-1,n}{1} \vT^1{}_{(n-1)n} \Bigl(
- \delta_{i1} \vT^j{}_{(n-1)n}
+ \delta_{j(n-1)} (\vT^1{}_{in} + \delta_{i1} \vT_n)
\\
&\qquad\qquad\qquad\qquad\qquad - \delta_{jn} (\vT^1{}_{i(n-1)} + \delta_{i1} \vT_{n-1})
\Bigr)
\\
& \quad\, + \delta_{i1} \tL^{-1} \bigl(\delta_{j(n-1)} \ve_n - \delta_{jn} \ve_{n-1} \bigr) \Bigl(\vT^1{}_{(n-1)n} \tL \wtot{n-1,n}{1} \Bigr),
\endaligned
\ee
and torsion scalars according to $\Tscr^k{}_{ij} = \Tscr_{\dom}^k{}_{ij}+ \term^2_2$ with
\bel{Tdom}
\aligned
\Tscr_{\dom}^k{}_{ij}
& \coloneqq \Nbf(\vT^k{}_{ij}) + \delta_{i\geq 2} \wt{i-1}{i} \vS_{i-1}{}^i \vT^k{}_{j(i-1)}
- \delta_{j\geq 2} \wt{j-1}{j} \vS_{j-1}{}^j \vT^k{}_{i(j-1)}
\\
 &\quad + \delta_{k<n} \wt{k}{k+1} \vS_k{}^{k+1} \vT^{k+1}{}_{ij} \\
& \quad\,
- \delta_{k(j-1)} \tL^{-1} \ve_i\bigl(\tL\wt{j-1}{j} \vS_{j-1}{}^j\bigr)
+ \delta_{k(i-1)} \tL^{-1} \ve_j\bigl(\tL\wt{i-1}{i} \vS_{i-1}{}^i\bigr).
\endaligned
\ee
These two evolution operators are further decomposed later on, into sources that are integrable in time and others whose signed integral remains bounded but may oscillate.

\subsection{Differential structure of the Einstein equations}
\label{subsec:equations-hyperbolic}

\paragraph{A second decomposition of the equations.}

We now separate the terms containing the highest spatial derivatives, with $\term^p_{m;l}$ as in~\autoref{def:difford-3}. The fields $\va,\tL,\ve$ have order zero and $\vS,\vT,\vb$ have order one. In particular $\log\vL=\log\tL-\vatot$ in the formulas below.

\paragraph{Constraints.}

The Iwasawa and commutator constraint operators \eqref{Iscr}--\eqref{Cscr} require no decomposition but we repeat them here for completeness of the presentation:
\bse\label{second-constr}
\bel{second-IC}
 \Iscr_i^j = \ehat^{*j}(\ve_i) - \delta_i^j, \qquad 1\leq i\leq j \leq n,\qquad \Cscr_{jk} =[\ve_j,\ve_k] - \smallsum_i \vT^i{}_{jk} \ve_i .
\ee
The Hamiltonian and momentum constraint operators are
\bel{second-HJ}
\aligned
\Hscr & =- 2 \sum_k \wtot{k}{} \ve_k\bigl(\ve_k(\vatot- \va^k) - \vT_k\bigr) + \term^0_{2;1},
\\
\Jscr_i & = 2 \ve_i(\vb^i- \vbtot) + \sum_j \bigl( \ve_j(\vS_i{}^j) + \wt{j}{i} \ve_j(\vS_j{}^i) \bigr) + \term^0_{2;1},
\endaligned
\ee
\ese
where $\term^0_{2;1}$ are quadratic terms in the first derivatives $\ve(\va),\vb,\vS,\vT$, some of them multiplied by wall brackets.

\paragraph{Evolution equations.}

On the other hand, the frame and metric exponents evolve with the (exact) evolution operators
\bse\label{second-evol}
\be
\Escr_j  = \Nbf(\ve_j) - \smallsum_i \delta_{i<j} \wt{i}{j} \vS_i{}^j \ve_i,\qquad \Ascr^i  = \Nbf(\va^i) - \vb^i,
\ee
the metric velocities have the evolution operator
\be
\Bscr^i= \Nbf(\vb^i)+ \wtot{i}{} \ve_i\big(\ve_i(\log\vL-\vatot+2 \va^i)+ \vT_i\big)-\smallsum_k\wtot{k}{} \ve_k\big(\ve_k(\va^i)-\vT^i{}_{ik} \big)+ \term^1_{2;1},
\ee
in which the lower-order terms are quadratic in first derivatives and have at least one wall bracket as the notation indicates. The shear scalars evolve with the operators
\be
\aligned
\Sscr_i{}^j & = \Nbf(\vS_i{}^j)
+ \delta_{i<j} \Bigl( \wtot{j}{} \bigl(
2 \ve_i\ve_j(\log\vL-\vatot+ \va^i+ \va^j)
+ \ve_i(\vT_j) + \ve_j(\vT_i) \bigr) \\
& \qquad\qquad\qquad\qquad + \smallsum_k \bigl( \wtot{j,k}{i} \ve_k(\vT^i{}_{jk}) + \wtot{k}{} \ve_k(\vT^j{}_{ik}) \bigr)
+ \term^1_{2;1} \Bigr),
\endaligned
\ee
where we included~$\delta_{i<j}$ so that $\Sscr_i{}^j$ is defined for any $1\leq i,j\leq n$ and vanishes unless $i<j$.
Finally, torsion scalars evolve with
\be
\Tscr^k{}_{ij} = \Nbf(\vT^k{}_{ij}) - \wt{k}{j} \ve_i(\vS_k{}^j) + \wt{k}{i} \ve_j(\vS_k{}^i)
+ \term^1_{2;1} .
\ee
\ese

\paragraph{Specialization to the billiard-time gauge.}
From now on we impose the billiard-time gauge~\eqref{billiard-time-gauge}. We supplement the equations of~\autoref{thm:stable-equations} with the algebraic condition
\bel{lapse-choice-sec3}
 \Lscr\coloneqq\tL-1=\vL e^{\vatot}-1=0,\qquad
 \Nbf=\del_t,\qquad \Lscr_{\dom}=\Lscr,\quad \Lscr_{\sub}=0.
\ee
The derivatives of $\tL$ disappear from~\eqref{Sdom} and~\eqref{Tdom}. The Hessian of the lapse in~\eqref{eq:ST-general-weingarten} still contributes to the evolution. In~\eqref{second-evol} we use
\be
 \ve_i(\log\vL)=-\ve_i(\vatot),\qquad
 \ve_i\ve_j(\log\vL)=-\ve_i\ve_j(\vatot).
\ee
The metric exponents thus determine the lapse and its derivatives without a separate boundary condition.

\section{Squeezing estimates of the dominant billiard}
\label{sec:squeezing-dominant}

\subsection{Geometry of cosmological billiards}

\paragraph{Dominant walls.}

We study the billiard obtained by keeping only the dominant terms of the Einstein equations at a fixed spatial point in the evolution of the metric exponents and velocities~$\va,\vb$ and ignoring the evolution of shear and torsion scalars~$\vS,\vT$. We use the geometry of the chamber to derive squeezing estimates and examine their consequences for the asymptotic behavior of the position and velocity in this model problem.

At each spatial point, the dominant evolution equations~\eqref{Adom-Bdom} and Hamiltonian constraint~\eqref{Hdom-all} describe a particle moving in a sum of exponential potentials. We keep the coefficients $C_A$ fixed in this model.

The dominant potential~\eqref{Udom} is written as
\be
\aligned
\Ucal_{\dom} & = \sum_{A\in\Acal} C_A^2 e^{-2 \,w_A\cdot\va},
\qquad && \Acal \coloneqq \{1,\dots,n\}
\\
C_1 \, & \! \coloneqq \frac{1}{2} \vT^1{}_{(n-1)n}, \quad
&&C_A \coloneqq \frac{1}{2} \vS_{A-1}{}^A, \quad 2 \leq A\leq n,
\endaligned
\ee
where the $n$~dominant wall brackets are written in terms of $n$~linear forms~$w_A$ on~$\RR^n$ defined as
\bel{wA-concrete-walls}
\aligned
e^{-2 \,w_1\cdot\va} & \coloneqq \wtot{n-1,n}{1}, \qquad &
w_1\cdot\va & = \va^1 + \vatot - \va^{n-1} - \va^n = 2 \va^1 + \smallsum_{j = 2}^{n-2} \va^j,
\\
e^{-2 \,w_A\cdot\va} & \coloneqq \wt{A-1}{A}, \qquad &
w_A\cdot\va & = \va^A - \va^{A-1}, \qquad 2 \leq A\leq n.
\endaligned
\ee
To focus on the leading dynamics of the metric exponents and velocities~$\va,\vb$, we ignore the time variation of the torsion and shear scalars~$C_A$ appearing in~$\Ucal_{\dom}$, whose effect will prove to be subdominant later on.
We also assume
\be
C_A \neq 0, \qquad A\in\Acal.
\ee

The kinetic term in~$\Hscr_{\dom}$, and the evolution equation, involve the Wheeler--de Witt metric~\eqref{equa-WdW}, a quadratic form on~$\RR^n$ with components $G_{ij} = \delta_{ij} - 1$, namely
\be
G(u,v) \coloneqq \smallsum_i (u^i v^i) - \smallsum_i u^i \smallsum_j v^j, \qquad u,v\in\RR^n.
\ee
This quadratic form has Lorentzian signature $(-,+,\dots,+)$.
With respect to this metric, standard basis vectors of~$\RR^n$ are null and have negative scalar products with respect to~$G$; we choose time-orientation such that they are future-oriented.
Their sum denoted by~$\barreV$ is \emph{future timelike}, with
\bel{barreV-def}
\barreV^i =1, \qquad
G(\barreV,\barreV) =-n(n-1) < 0, \qquad
G(\barreV,\va) =- (n-1) \vatot.
\ee
We also introduce the \emph{future timelike cone} $\IntCone\coloneqq\{u\in\RR^n\mid G(u,u)<0,G(u,\barreV)<0\}$.
We also denote by~$G$ the inverse metric, which acts on one-forms, and we find $G^{ij} = \delta^{ij} - 1/(n-1)$.

\paragraph{The billiard chamber and its edges.}

Up to some shifts due to the coefficients~$C_A^2$, the potential tends to confine~$\va$ to the polygonal region~$\Chamber(w)$, defined next.

\begin{definition}\label{def:billiard-chamber}
The \niceword{cosmological billiard chamber} is the region
\be
\Chamber(w) = \bigl\{\va\in\RR^n \bigm| w_A\cdot\va > 0 \text{ for all } A \in \Acal \bigr\}.
\ee
\end{definition}
The causal character of this chamber changes at $n=10$, as we show in~\autoref{prop:chamber-future} below.

By virtue of~\autoref{lem:edge-basis} below, the one-forms $(w_A)_{A\in\Acal}$ constitute a basis.  Decomposing $\va$ in the dual basis~$w^A$, we obtain
\be
\va = \sum_{A\in\Acal} (w_A\cdot\va) w^A.
\ee
From this decomposition, the billiard chamber can be described as the interior of the convex hull of the $n$~rays $[0,+ \infty)w^A$ for $A\in\Acal$. We call these rays the \emph{edges of the billiard chamber.}

\begin{lemma}[The edge vectors dual to the dominant wall forms]\label{lem:edge-basis}
The $n$ dominant wall one-forms~$w_A$ are \emph{linearly independent}, hence have a dual basis $(w^A)$ consisting of $n$ \niceword{edge vectors} with
\be
w_A\cdot w^B = \delta_A^B, \qquad A,B \in \Acal.
\ee
The vectors~$w^A$ have components $w^{Ai} = \frac{1}{n-1} ( A - \delta_{A=n}) - \delta_{i<A}$ and their associated one-forms $G(\cdot,w^A)$ have components
\be
  w^A{}_i = \smallsum_j G_{ij} w^{Aj} =- \delta_{i<A} - \delta_{A<n}.
\ee
 Consequently, one has
\be
\aligned
G(w^1,\vb) & =- \vbtot,
\\
G(w^A,\vb) & =- \vbtot - \vb^1 - \dots - \vb^{A-1}, \qquad 2 \leq A\leq n-1,
\\
G(w^n,\vb) & =- \vbtot + \vb^n.
\endaligned
\ee
\end{lemma}

\begin{proof}
To prove that $(w_A)$ is a basis, it suffices to check mechanically that $w_A\cdot w^B= \sum_i w_{Ai}w^{Bi} = \delta_A^B$ using the proposed expression of~$w^{Bi}$. For $A\geq2$, we find $w_A\cdot w^B= w^{BA}-w^{B(A-1)}= \delta_A^B$. For $A=1$, we have
\be
 w_1\cdot w^B = B-\delta_{B=n}-2 \delta_{1<B}-\smallsum_{i= 2}^{n-2} \delta_{i<B}= \delta_1^B .
\ee
Lowering the index with $G_{ij}= \delta_{ij}-1$ gives the remaining formulas.
\end{proof}

\paragraph{Causal geometry of the chamber.}

We first describe the causal character of the full chamber. We prove the following proposition in~\autoref{subsec:proof-chamber-future}.\par

\Needspace{4\baselineskip}
\begin{proposition}[Causal nature of the billiard chamber]\label{prop:chamber-future}
\mbox{}
\bei

\item For $3\leq n\leq9$, the chamber is \emph{future timelike}, that is, it lies in the future timelike cone.

\item For $n\geq10$, the chamber is \emph{partly future}, that is, it contains both future timelike and spacelike vectors and does not meet the past light cone.

\eei
\noindent Furthermore, regardless of dimension, the boundary of the billiard chamber is \emph{contained in $n$~timelike hyperplanes}.
\end{proposition}

\paragraph{The restricted billiard chamber.}
For the integrated squeezing estimates of~\autoref{prop:basic-bounds-integrable} below, we need a future timelike vector $V$ for which all the wall evaluations $w_A\cdot V$ have a uniform positive lower bound after normalization. We write $\Vtot=\smallsum_i V^i$.

\begin{proposition}[Uniform bounds in the restricted billiard chamber]\label{prop:part-cone}
For every $n\geq3$, the \niceword{restricted billiard chamber}\footnote{The constants in this definition are not claimed to be optimal.}
\be
 \Chamberred(w)\coloneqq
 \Biggl\{V\in\Chamber(w)\ \Biggm|\
 \aligned
  w_A\cdot V &> \frac{1}{n^2}\smallsum_B w_B\cdot V,\qquad A\in\Acal,\\
  -G(V,V)&>\frac12\Vtot^2,\qquad \Vtot>0
 \endaligned
 \Biggr\}
\ee
contains the vector with components $V^i=i+1$ for $1\leq i\leq n$. For every $V\in\Chamberred(w)$ and $A,B\in\Acal$, one has
\be
 \frac{w_A\cdot V}{w_B\cdot V}<n^2-1,\qquad
 w_A\cdot V<\smallsum_B w_B\cdot V<\Vtot<2\smallsum_B w_B\cdot V<2n^2 w_A\cdot V .
\ee
\end{proposition}

The proof is given in~\autoref{subsec:proof-part-cone}. For a vector in the restricted billiard chamber, normalized to have $\Vtot=1$, we have $w_A\cdot V>1/(2n^2)$ for every wall and $\smallsum_i(V^i)^2<1/2$. Thus the normalized vectors stay uniformly away from both the walls and the light cone.
\par

\subsection{The squeezing theorem}
\label{subsec:squeezing-theo}

\paragraph{Dominant billiard equations.}

We now consider the dominant billiard system and establish estimates on the asymptotic behavior of its solutions.  We use the billiard time $t$ and take the initial time $t_0\geq3$ for this autonomous system.
In \eqref{Adom-Bdom} we implicitly used the metric~$G$ to define $\va_i = \smallsum_j G_{ij} \va^j = \va^i - \vatot$, and wrote $\Bscr_{\dom}^i= \del_t \vb^i+ \del\Ucal_{\dom}/\del\va_i$.

\begin{definition}\label{def:dominant-billiard}
The \niceword{dominant billiard evolution} system is defined as
\be
  \del_t \va = \vb, \qquad
  G(\cdot,\del_t \vb) =- \frac{\del\Ucal_{\dom}}{\del\va},
\ee
and is supplemented by the vanishing constraint equation
\be
  0 =G(\vb,\vb) + 2 \Ucal_{\dom}(\va).
\ee
\end{definition}

\paragraph{Statement of the squeezing properties.}

We call the following estimates \niceword{squeezing estimates} because they force the trajectory progressively farther from each wall in the sense that $w_A\cdot\va$ grows at least logarithmically. We prove them in~\autoref{subsec:dominant-squeezing-proof}. For squeezing estimates in more general Lorentzian polygonal billiards, we refer the reader to~\cite{LeFlochLeFloch-billiard-BKL}. In the Einstein evolution the coefficients vary, and we must also control products of exponentials associated with distinct walls. This leads to the ridge separation in~\autoref{subsec:rolling-regime}.

\begin{theorem}[Squeezing properties of the dominant billiard]\label{thm:dominant-billiard-squeezing}
 Consider the dominant billiard equations in~\autoref{def:dominant-billiard} with $C_A\neq 0$, $A\in\{1,\dots,n\}$. For any initial data $(\va_0,\vb_0) \in(\RR^n)^2$ satisfying the constraint equation ${G(\vb_0,\vb_0) + 2 \Ucal_{\dom}(\va_0)=0}$ and with $\vb_0$ future-oriented timelike, there exists a (unique) solution $[t_0,+ \infty) \ni t\mapsto(\va,\vb)$ of the evolution equations with $\va(t_0) = \va_0$ and $\vb(t_0) = \vb_0$ and it has the following properties for all times $t\in[t_0,+ \infty)$.
\bei

\item The constraint equation is obeyed.

\item The vector $\va- \va_0$ is future-oriented timelike for $t>t_0$.

\item The velocity~$\vb$ is future-oriented timelike and has a limit $\vb\to\vb_\infty$ as $t\to+ \infty$. When the chamber is future timelike (\/$3\leq n\leq 9$) this limit vanishes, $\vb_\infty=0$. When the chamber is partly future ($n\geq 10$) the limit may either vanish or be a future-oriented null vector in the (open) billiard chamber, that is, ${G(\vb_\infty,\vb_\infty)=0}$ and $\vb_\infty\in\Chamber(w)$.

\item For any (non-zero) future-oriented timelike vector $V\in\overline{\Chamber(w)} \cap \IntCone$ in the closure of the billiard chamber, namely with $w_A\cdot V\geq 0$ for all $A\in\Acal$, the component $-G(V,\vb)$ is positive and decreasing towards its limit $-G(V,\vb_\infty)$.

\item At all late enough times $t\geq t_*$, one has $\va\in\Chamber(w)$ and moreover the particle goes to future timelike infinity within the billiard chamber at a rate between logarithmic and linear
\be
\log t \lesssim \vatot \lesssim t , \qquad
\log t \lesssim w_A \cdot\va \lesssim t , \qquad t \geq t_*.
\ee

\item The dominant exponentials obey the pointwise and integral bounds
\be
e^{-2 \,w_A\cdot\va} \lesssim \frac{1}{t}, \qquad
\bigl( 1 + |w_A\cdot\va| \bigr) \, e^{-2 \,w_A\cdot\va} \in L^1([t_0,+ \infty)).
\ee
\eei
\end{theorem}

\subsection{Monotonicity and asymptotic estimates}
\label{subsec:dominant-squeezing-proof}

We prove~\autoref{thm:dominant-billiard-squeezing} by first controlling the velocity and then estimating the growth of the hyperbolic radius.

\vskip.2cm

\noindent{\bf 1.} By adding a large enough (future timelike) constant vector to~$\va$ and rescaling the coefficients~$C_A^2$ accordingly to keep $C_A^2 e^{-2 \,w_A\cdot\va}$ unaffected, we can assume for convenience that $\va_0$ is future timelike, with $-G(\va_0,\va_0) \geq 1$.

As for the Einstein equations, the constraint is propagated by the evolution equations, so imposing it at initial time implies it for all times. The constraint implies that $G(\vb,\vb) =-2 \Ucal_{\dom} < 0$ hence $\vb$ is timelike.  Since the two timelike cones are disconnected, it remains future-oriented hence $\va-\va_0$ is future timelike for $t>t_0$. Since $\va_0$ is future timelike, $\va$~also remains future timelike.

\vskip.2cm
\noindent{\bf 2.} For $V\in\overline{\Chamber(w)} \cap \IntCone$, we have $-G(V,\vb)>0$ because these two vectors are future timelike.  The time derivative is
\bel{dissip-Vb}
\del_t G(-V,\vb) =- \sum_A 2 \,(w_A\cdot V) C_A^2 e^{-2 \,w_A\cdot\va} < 0
\ee
since the coefficients obey $w_A\cdot V\geq 0$ and do not all vanish thanks to $V\neq 0$.  On the maximal forward interval, one fixed interior timelike $V$ suffices to bound $|\vb|$, since $-G(V,\cdot)$ controls the Euclidean norm on the future cone. Thus $\va$ stays bounded on finite time intervals and the smooth ordinary differential equation extends for all future times. Taking $n$ linearly independent such vectors, we obtain convergence of all velocity components. The limit $\vb_\infty$ is future causal by continuity.
By integration, this yields the stated linear upper bound on~$\va$.
Another consequence of the sign in~\eqref{dissip-Vb} is that its right-hand side is integrable in time; by selecting $V\in\Chamber(w) \cap \IntCone$ so that all $w_A\cdot V>0$ we learn that all $e^{-2 \,w_A\cdot\va} \in L^1([t_0,+ \infty))$.
In particular, $-G(\vb,\vb) = 2 \Ucal_{\dom}$ is integrable hence its limit $-G(\vb_\infty,\vb_\infty)$ must vanish.

The limit $\vb_\infty$ must belong to the closure $\overline{\Chamber(w)}$ as otherwise some component $-2 \,w_A\cdot\va$ would grow linearly in time, which contradicts integrability of~$e^{-2 \,w_A\cdot\va}$.
Suppose $\vb_\infty\ne0$. Since $\va/t\to\vb_\infty$, every wall with $w_A\cdot\vb_\infty>0$ has exponentially decaying potential. The other walls disappear upon pairing the acceleration with $\vb_\infty$. Integrating from $t$ to infinity and using nullity, we obtain $-G(\vb_\infty,\vb)=O(e^{-ct})$ for some $c>0$. Since $\vb$ is bounded, the identity
\be
 -G(\vb,\vb)=(\vbtot+|\vb|)(\vbtot-|\vb|)
 \leq \frac{2\vbtot}{(\vb_\infty)_{\rm tot}}\,G(-\vb_\infty,\vb)
\ee
gives exponential decay of the entire potential and hence of the acceleration. Thus $\va-t\vb_\infty$ stays bounded. A wall with zero limiting normal velocity would have bounded height, contradicting decay of its potential since $C_A\ne0$. For $3\leq n\leq9$ the open chamber is timelike, so $\vb_\infty=0$. For $n\geq10$ the chamber also contains null directions.

For any future timelike vector~$v$, we have $2\Ucal_{\dom} \leq-G(\vb,\vb) \lesssim G(-v,\vb)^2$, from which a calculation yields a uniform upper bound $\del_t (1/G(-v,\vb)) \lesssim 1$ as $t\to+ \infty$.  This implies $G(-v,\vb) \gtrsim 1/t$ and $G(-v,\va) \gtrsim\log t$.  As special cases, $\vatot\gtrsim\log t$ and $-G(\va_0,\va) \gtrsim\log t$.

\vskip.2cm
\noindent{\bf 3.} We define the hyperboloidal time $\rho^2 =- G(\va,\va)$, which is monotonically increasing: $\del_t\rho^2 =-2G(\va,\vb) > 0$ since $\va,\vb$ are both future timelike. Our initial set-up ensures that $\rho^2 \geq 1$ initially hence at all times.  In fact, $-G(\va- \va_0,\va) \geq 0$ because both vectors are future timelike, hence the previous bound yields $\rho^2 \geq-G(\va_0,\va) \gtrsim\log t$; in particular $\rho\to+ \infty$ as $t\to+ \infty$.

Consider next the (reverse Cauchy--Schwarz) inequality
\bel{CS-bbab}
2 \Ucal_{\dom} = \sum_{A\in\Acal} 2C_A^2 e^{-2 \,w_A\cdot\va} =-G(\vb,\vb) \leq G(- \va,\vb)^2/(-G(\va,\va)) =(\del_t\rho)^2.
\ee
It implies an upper bound $-w_A\cdot\va\leq C+\log\del_t\rho$ for some $C>0$, which we relax to $2(1-w_A\cdot\va)\leq C + \rho\del_t\rho$ thanks to $\rho\geq 1$ and $2\log x\leq x$ for all $x>0$.
Differentiating $\rho\del_t\rho=-G(\va,\vb)$, we obtain
\bel{derivative-of-rho-deltau-rho}
\del_t(\rho\del_t\rho) = \sum_{A\in\Acal} 2 C_A^2 e^{-2 \,w_A\cdot\va} (1-w_A\cdot\va)
\leq (C+ \rho\del_t\rho) \Ucal_{\dom}.
\ee
This bound and the integrability of $\Ucal_{\dom}$ imply that $\rho\del_t\rho$ is bounded.
By $\rho^2\gtrsim\log t$ we get $\del_t\rho\lesssim(\log t)^{-1/2}$.
The upper bound~\eqref{CS-bbab} then shows that wall exponentials tend to zero, namely $w_A\cdot\va\to + \infty$, as $t\to+ \infty$.
The identity~\eqref{derivative-of-rho-deltau-rho} then states that $\rho\del_t\rho$ is monotonically decreasing at sufficiently late times.  Hence $\rho\del_t\rho$ has a limit and the dissipation term is integrable, whence $(w_A\cdot\va) e^{-2 \,w_A\cdot\va} \in L^1([t_0,+ \infty))$.  Since $\del_t(\rho^2)$ is bounded, $\rho^2$ grows at most linearly, $\rho^2\lesssim t$.

\vskip.2cm
\noindent{\bf 4.} Finally, $\del_t(\rho^2/\del_t(\rho^2)) =1- \rho^2 \del_t^2(\rho^2)/(\del_t(\rho^2))^2 \geq 1$ at late times since $\rho^2$ is positive, increasing, and concave at late times.  This gives an upper bound $\del_t(\rho^2)/\rho^2 \lesssim 1/t$ hence $(\del_t\rho)^2 \lesssim \rho^2/t^2 \lesssim 1/t$.
The inequality~\eqref{CS-bbab} provides a pointwise bound $e^{-2 \,w_A\cdot\va} \lesssim (\del_t\rho)^2 \lesssim 1/t$, which immediately implies $w_A\cdot\va\gtrsim\log t$, concluding the proof of~\autoref{thm:dominant-billiard-squeezing}.

\section{Pointed rolling developments}
\label{sec:development}

\subsection{The notion of rolling regime}
\label{subsec:rolling-regime}

\paragraph{Non-degeneracy condition.}

In the billiard language, the Belinski--Khalatnikov--Lifshitz conjecture only describes the (approximately) free motion far from all walls, namely when all dominant exponentials are tiny, and the collisions against single walls where one exponential $e^{-2 \,w_A\cdot\va}$ approaches its upper bound given in~\autoref{thm:dominant-billiard-squeezing} and the velocity~$\vb$ undergoes a Lorentzian reflection.
Clearly, some (non-generic) billiard trajectories may approach the intersection of two walls, namely two exponentials $e^{-2 \,w_A\cdot\va}$ may simultaneously approach their upper bound.  To stay consistent with the set-up of the BKL conjecture, we intend to \emph{exclude} the vicinity of such wall intersections, or \emph{ridges}.

Avoiding ridges allows for a detailed description of billiard trajectories \emph{beyond} the squeezing properties of general trajectories in~\autoref{subsec:squeezing-theo}. Specifically, we are going to introduce a well-chosen regime which we dub \emph{rolling regime}, with the following features.
\begin{itemize}

\item \textbf{Wall coefficients.} To control all dominant wall brackets by $\Ucal_{\dom}$, we impose a lower bound on the relevant shear or torsion coefficient. More precisely, the coefficient\footnote{The signs of the reference frame vectors may be chosen initially so that non-vanishing dominant wall coefficients are positive, but this convention may be \emph{violated dynamically} as the wall coefficients may change signs far from the corresponding wall.  This phenomenon occurs in dimension $n=3$ but is avoided in higher dimension in our construction.} $|C_A|$ is required to be bounded below by a threshold denoted by $e^{- \hstop}$ below, except when $\va$ approaches another wall $w_B\cdot\va=0$, $B\neq A$.

\item \textbf{Wall heights.} The trajectory remains in the closed billiard chamber, namely $w_A\cdot\va\geq0$ for every $A\in\Acal$.

\item \textbf{Compression.} The compression rate $\hcomp$ bounds the volume exponent $\vatot$ from below. We require both $e^{-\vatot}\leq e^{-\hcomp}$ and $\vbtot=\del_t\vatot\geq\del_t\hcomp$. This avoids trajectories for which the volume exponent grows too slowly. Large differences in compression across a spatial slice would make it difficult to pass from energy estimates to pointwise estimates.

\item \textbf{Ridge avoidance.} We require that subdominant exponentials $e^{-2 \,(w_A+w_B) \cdot\va}$ with $A\neq B$ are bounded above by a prescribed function, denoted by $e^{-4\,\fsub(\vatot)}$ below. This helps ensure that all subdominant terms in the Einstein equations can be controlled, leading to detailed piecewise approximations to the whole spacetime metric.

\end{itemize}
These fundamental rolling conditions are complemented by bounds on derivatives of the \STabLe\ variables.  We study the geometry of a given development here, its existence in~\autoref{part:2} under the fundamental rolling conditions, and in~Parts~\ref{part:3} and~\ref{part:4} the probabilistic selection of data and observers that ensure these conditions hold.

\paragraph{Rate functions describing the rolling regime.}

The triple below fixes the two switching levels and the margins at the walls and ridges. We distinguish conditions on these prescribed functions from bounds on the solution and its derivatives. We take $t_0\geq3$ throughout the rolling regime, so that $\log t>1$ and $\log\log t>0$ for $t\geq t_0$. The rates remain defined at earlier times. In estimates, $2+t\asymp t$ and $1+\log(2+t)\asymp\log t$.

\begin{definition}\label{def:rolling-triple}
A \niceword{rolling triple} $(\fsub,\hcomp,\hstop)$ consists of three smooth nondecreasing functions given as follows
\bei

\item the \niceword{ridge thickness} $\fsub:(0,+ \infty) \to[1,+ \infty)$,

\item the \niceword{compression rate} $\hcomp:[0,+ \infty) \to(0,+ \infty)$ (lower bound on the volume exponent),

\item the \niceword{wall stop rate}\footnote{The wall condition $|C_A|\geq e^{-\hstop}$ gives $\log|C_A|\geq-\hstop$. Thus the level $C_A^2e^{-2w_A\cdot\va}=1$ lies at $w_A\cdot\va=\log|C_A|\geq-\hstop$ whenever this condition applies.} $\hstop:[0,+ \infty) \to[0,+ \infty)$.

\eei
One defines the \niceword{subdominant rate} by
\bel{eq:subdominant-rate}
 \hsub(t)\coloneqq\fsub(\hcomp(t)),\qquad t\geq0 .
\ee
The triple is \niceword{admissible} if it satisfies the following size, decay and moving entrance conditions. For all sufficiently large $t$ and all $v\geq8n^2$ one requires
\bel{eq:basic-rate-bounds}
\aligned
1 & \leq \fsub(v) < v/(4n^2), \qquad
& 0 & \leq \hstop(t) \leq \frac{1}{4} \log(1+t),
\\
0 & < \hcomp(t) < \sqrt{t}, \qquad
& 0 & < \del_t\hcomp(t) < \frac{1}{2\sqrt{t}} .
\endaligned
\ee
The subdominant rate and the two time-dependent functions must satisfy
\bel{hsub-is-big}
\hsub - 4\hstop - 4\log t \to + \infty, \qquad t\to+ \infty,
\ee
and one requires the decay estimate
\bel{eq:triple-bracket-decay}
 \frac{e^{2\hstop(t)}(1+\hstop(t))^2}{\hcomp(t)}\longrightarrow0\qquad(t\to+\infty).
\ee
Finally, $\hsub$ must be eventually concave and for each fixed $D\geq1$ there must exist $\kappa>0$ such that for every sufficiently large $t_{\rm in}$ one has
\bel{eq:triple-entrance}
 \hsub(t_{\rm in}+\kappa xy)\leq\tfrac32\fsub(x)
 \quad\text{whenever}\quad \hcomp(t_{\rm in})\leq x\leq y,\quad \fsub(y)\leq Dx .
\ee
\end{definition}
The switching levels depend on $\hsub(t)$. At the actual position, the separation of the walls involves $\fsub(\vatot)\geq\hsub(t)$.
The two conditions on compression have different uses. Integrating $\vbtot\geq\del_t\hcomp$ propagates the initial lower bound for $\vatot$. The derivative inequality also bounds $1/\vbtot$ pointwise, which the bound on $\vatot$ alone cannot do. The last condition~\eqref{eq:triple-entrance} limits the displacement of the entrance level during a flight. It allows us to infer motion towards the wall from a change of height over a time interval.
\phantomsection\label{rates:use:4021}

\paragraph{Additional estimates on the rates.}
For future inextendibility we shall need a further condition on the triple
\bel{eq:ibis-time-rate}
 \log t=o(\hsub(t))\qquad(t\to+\infty).
\ee
The gap in~\eqref{hsub-is-big} alone allows $\hsub$ to grow at the same rate as $\log t$. The first of the three bounds below implies~\eqref{eq:ibis-time-rate}. We specify separately where we use these bounds. With $c,\eta>0$ and $C_0\geq1$, the bounds for large $t$ are
\bel{eq:long-time-rate-bounds}
 \hsub(t)\geq c t^\eta,\qquad
 \hsub(t)\log t\lesssim\sqrt t,\qquad
 e^{\hstop(t)}\leq C_0\log t.
\ee
The first absorbs polynomial factors in exponentially small errors. The second compares the switching level with the time scale of a flight. The last limits the loss in division by an active coefficient. In particular the first case of~\autoref{prop:basic-bounds-frame} below needs only the wall stop bound in~\eqref{eq:basic-rate-bounds}.

For the duration estimates we first seek the bounds on $\min(\vatot,t\vbtot)$ and $\hsub$ along the reference trajectory in~\eqref{eq:flight-power-consequences}. One sufficient choice of rates, for a common $0<\eta_{\rm c}<1/2$ and all sufficiently large $t$, is
\bel{eq:power-cutoff-rates}
 \hcomp(t)\gtrsim (2+t)^{\eta_{\rm c}},\qquad
 \del_t\hcomp(t)\gtrsim (2+t)^{\eta_{\rm c}-1},\qquad
 \hsub(t)\lesssim (2+t)^{\eta_{\rm c}/2}.
\ee
These inequalities imply~\eqref{eq:flight-power-consequences} below under the compression conditions. We shall also verify the latter estimates directly on the trajectory. Neither~\eqref{eq:power-cutoff-rates} nor the three bounds in~\eqref{eq:long-time-rate-bounds} are part of admissibility.

\par

\subsection{Truncated Gevrey bounds in the rolling regime}
\label{subsec:truncated-pointwise-gevrey}
\paragraph{The moving and fixed frames.}

We use the moving Iwasawa frame $\ve$ to define the \STabLe\ variables and write their evolution equations. We measure the spatial derivatives of their scalar components in the fixed frame $\ehat$. In particular, $\ehat\ehat f$ denotes the collection of ordered second derivatives $\ehat_i(\ehat_j f)$, $1\leq i,j\leq n$.
We call $I=(i_1,\ldots,i_J)\in\{1,\ldots,n\}^J$ an \niceword{ordered multi-index} of length $|I|=J$. The order matters since the frame fields need not commute. For a scalar $f$ we write
\be
\ve_I(f) \coloneqq \ve_{i_1} \dots\ve_{i_J}(f) \coloneqq \ve_{i_1} \bigl(\ve_{i_2} \bigl(\dots\ve_{i_J}(f) \dots\bigr) \bigr).
\ee
For a tensor $A$ we use the corresponding Lie derivatives, namely
\be
\ve_I(A) \coloneqq \Lcal_{\ve_{i_1}} \bigl(\Lcal_{\ve_{i_2}} \bigl(\dots \Lcal_{\ve_{i_J}}(A) \dots\bigr) \bigr).
\ee

\paragraph{Pointwise Gevrey norms.}
For $s>1$, $R>0$ and $N\in\mathbb N\cup\{0,+\infty\}$, we set $\ehat_I=\ehat_{i_1}\cdots\ehat_{i_J}$, with the identity for the empty multi-index. For the rolling conditions we take the maximum over the ordered derivatives, while in the estimates of~\autoref{part:2} we sum the contributions of the different orders. On $\Mcal_t$ we use the following two \niceword{truncated pointwise Gevrey norms}
\bse
\bel{eq:rolling-pointwise-max}
 \|f\|_{G^\infty_{s,R|N},\max}
 \coloneqq\sup_{0\leq J\leq N}\frac{R^J}{(J!)^s}
 \max_{|I|=J}\|\ehat_I f\|_{L^\infty(\Mcal_t)},
\ee
\bel{eq:rolling-pointwise-sum}
 \|f\|_{G^\infty_{s,R|N}}\coloneqq\sum_{J=0}^N\frac{R^J}{(J!)^s}
 \Big(\sum_{|I|=J}\|\ehat_I f\|_{L^\infty(\Mcal_t)}^2\Big)^{1/2}.
\ee
\ese
We take the maximum over scalar components of a collection. The moving frame and coframe have matrices $P^p_i=\ehat^{*p}(\ve_i)$ and $(P^{-1})^i_p=\ve^{*i}(\ehat_p)$.
The positive-order Gevrey seminorm $\|f\|_{\dot{G}^\infty_{s,R|N}}$ omits the term $J=0$. We omit the truncation index when $N=+\infty$.
We use $R$ for a generic Gevrey radius. On the same spatial ball of radius $r(t)$ in the metric $g_{\ehat}$, we use $R_\infty(t)$ for the pointwise Gevrey bounds and $R_2(t)$ for the energy estimates of~\autoref{part:2}. The subscripts refer to the spatial norms $L^\infty$ and $L^2$, independently of the truncation order.

\paragraph{Pointwise rolling bounds.}
For a flow we keep $s$ fixed and allow the remaining parameters to depend on time.

\begin{definition}\label{def:pointwise-rolling-regime}
Fix a frame $\ehat$ on an $n$-dimensional manifold $\Mcal$ with possibly empty smooth boundary, and a rolling triple $(\fsub,\hcomp,\hstop)$ satisfying~\eqref{eq:basic-rate-bounds} and~\eqref{hsub-is-big}. A \STabLe\ flow on $[t_0,\tmax)$, or a \STabLe\ data set on a single slice, compatible with $\ehat$ in the sense of~\autoref{def:stable-flow}, is in the \niceword{pointwise rolling regime} at order $\Klow\geq1$ with parameters $s>1$, $R_\infty>0$, $\Xi_{\vS},\Xi_{\va},\Xi_{\ve}\geq1$ and $0<\deltab<1$ if the following conditions hold at every point of each slice~$\Mcal_t$.
\bei

\item The \niceword{fundamental rolling conditions} comprise the \niceword{compression inequalities}, the \niceword{nonnegative wall-height condition} and the \niceword{ridge inequality}. In formulas, one requires
\bel{eq:fundamental-rolling-pointwise}
\aligned
 \hcomp(t)&\leq\vatot,\qquad \del_t\hcomp(t)\leq \vbtot,\\
w_A\cdot\va &\geq0,\qquad && A\in\Acal, \\
\fsub(\vatot) & \leq (w_A+w_B) \cdot\va/2, \quad &&A\neq B\in\Acal,
\endaligned
\ee
together with either of the following two \niceword{wall conditions}.
\bei

\item For some wall $A\in\Acal$, one has $|C_A| \geq e^{- \hstop}$ and $w_A\cdot\va \leq \fsub(\vatot)$.

\item For all walls $A\in\Acal$, one has $|C_A| \geq e^{- \hstop}$ .
\eei

\item The \niceword{rolling bounds at order $\Klow$} are
\bel{equa-allbounds}
\aligned
 \|\vS,\vT\|_{G^\infty_{s,R_\infty|\Klow-1},\max}
    &\leq\Xi_{\vS},&
 \|\vb\|_{G^\infty_{s,R_\infty|\Klow-1},\max}
    &\leq\deltab,\\
 \|P-\Id,P^{-1}-\Id\|_{G^\infty_{s,R_\infty|\Klow},\max}
    &\leq\Xi_{\ve},&
 \|\va\|_{G^\infty_{s,R_\infty|\Klow},\max}
    &\leq\Xi_{\va}.
\endaligned
\ee
\eei
\end{definition}

By~\eqref{eq:basic-differential-orders}, $\vS,\vT,\vb$ have differential order one, so only $\Klow-1$ spatial derivatives enter~\eqref{equa-allbounds}. The exponents and the two frame matrices have order zero and are estimated through $\Klow$. For $\Klow=+\infty$ the bounds hold at every finite order with the same radius. In~\autoref{part:1} we use only $\Klow=2$. The summed norm dominates the maximum at the same radius. Conversely, counting the $n^J$ ordered derivatives gives $\|f\|_{G^\infty_{s,R|N}}\leq\|f\|_{G^\infty_{s,R_\infty|N},\max}/(1-\sqrt n\,R/R_\infty)$ for $0<R<R_\infty/\sqrt n$, uniformly in $N$.
At $J=0$ we recover the \niceword{order-zero rolling bounds}
\bel{equa-some-bounds}
\aligned
\max\bigl( |\vS_i{}^j|, \ |\vT^i{}_{jk}| \bigr) & \leq \Xi_{\vS}, \qquad
&   |\vb^i| & \leq \deltab,
\\
\max\bigl( |\ehat^{*i}(\ve_j) - \delta^i_j|, \ |\ve^{*i}(\ehat_j) - \delta^i_j| \bigr) & \leq \Xi_{\ve},
& |\va^i| & \leq \Xi_{\va} .
\endaligned
\ee

\paragraph{Moving derivatives and error functions.}
Since $\ve_i=\sum_p P^p_i\ehat_p$, we have
\be
 \ve_i\ve_j(f)=\sum_{p,q}P^p_iP^q_j\ehat_p\ehat_q(f)
             +\sum_{p,q}P^p_i \ehat_p(P^q_j)\ehat_q(f) .
\ee
Only one derivative of $P$ occurs. Since $|P^p_i|\leq\Xi_{\ve}$ by the unit diagonal and $\Xi_{\ve}\geq1$ and $|\ehat_p(P^q_j)|\leq \Xi_{\ve}/R_\infty$, the first and second moving derivatives satisfy the corresponding bounds in~\eqref{equa-allbounds} up to factors $n \Xi_{\ve}$ and $2n^2 \Xi_{\ve}^2$, respectively, whenever the indicated orders are available. For higher orders we use the change of frame estimate~\eqref{eq:frame-derivative-conversion} in~\autoref{lem:zpi-bound} below.
The following functions collect the factors in the bounds for $\term^0_1$ and $\term^0_2$ of~\autoref{def:difford-3}. They include the cost of changing frames, the powers of $R_\infty^{-1}$ and the factor $(2!)^s$ for two derivatives.

\begin{definition}
Under the conditions of~\autoref{def:pointwise-rolling-regime},
one defines for $\Klow\geq1$ the \niceword{first-order error function}
\bel{equa-Phione}
\Phi_1 \coloneqq \Phi_{1,0} \, e^{2 \hstop- \hsub/4},\qquad \Phi_{1,0} \coloneqq \frac{\Xi_{\ve}(\Xi_{\va}+\Xi_{\ve})}{R_\infty} + \Xi_{\vS} ,
\ee
and for $\Klow\geq2$ the \niceword{second-order error function}
\bel{equa-Phitwo}
\Phi_2 \coloneqq \Phi_{2,0}\, e^{4\hstop- \hsub/2} = 2^s (\Phi_1)^2,\qquad \Phi_{2,0} \coloneqq 2^s (\Phi_{1,0})^2 .
\ee
\end{definition}
In estimating time integrals of $\Phi_2$, we must compare the loss $e^{4\hstop}$ from division by wall coefficients with the decay $e^{-\hsub/2}$.

\paragraph{Admissible rolling parameters.}
We define the spatial radius by
\bel{eq:prescribed-spatial-radius}
 r(t)\coloneqq 3n\int_t^{+\infty}(1+\Xi_{\ve}(u))e^{-(n-1)\hsub(u)}\,du.
\ee
The variation of the wall heights across a slice depends on the ratio of this spatial radius to the Gevrey radius $R_\infty(t)$, as shown in~\autoref{lem:rolling-wall-separation} below.

\begin{definition}\label{def:admissible-rolling-parameters}
For a rolling triple as in~\autoref{def:rolling-triple}, the parameters of~\autoref{def:pointwise-rolling-regime} are called \niceword{admissible rolling parameters} if $s$ is fixed and
\bel{eq:rolling-parameter-bounds}
 \sup_{t\geq t_0}\bigl(\Phi_2(t)+e^{-\hsub(t)}\Xi_{\ve}(t)\bigr)<\infty,
 \qquad
 2\sqrt n\,(n-1)\Xi_{\va}(t)\frac{r(t)}{R_\infty(t)}\leq\frac{\hsub(t)}{12}
 \quad(t\geq t_0).
\ee
For future inextendibility one assumes~\eqref{eq:ibis-time-rate} on the triple and the following bounds on the parameters, with $\log^+x=\max(0,\log x)$, as $t\to+\infty$
\bel{eq:inext-admissible-rates}
 \log\Xi_{\va}(t)=o(\hsub(t)),\qquad
 \log\Xi_{\vS}(t)=o(\hsub(t)),\qquad
 \log^+(R_\infty(t)^{-1})=o(\hsub(t)).
\ee
\end{definition}
\phantomsection\label{rates:use:4190}

Since $\Xi_{\va},\Xi_{\vS}\geq1$, these four growth bounds are equivalent to $\log(2+t+\Xi_{\va}+\Xi_{\vS}+R_\infty^{-1})=o(\hsub)$. Indeed the sum lies between its largest term and four times that term. The radius here is the one used for pointwise derivatives and for the ratio $r/R_\infty$ in~\eqref{eq:rolling-parameter-bounds}. Boundedness of $\Phi_2$ in~\eqref{eq:rolling-parameter-bounds} does not imply its time integrability. On a Kasner epoch we keep the time integrals of the errors. During a bounce the discarded terms gain $e^{-2\hsub}$ in~\eqref{equa-err-fc}. For the squeezing estimates we compare the errors with the dominant potential, which yields the decaying relative error in~\eqref{eq:relative-wall-factor}.

\paragraph{Two choices of the rolling triple.}
We distinguish the thickness $\fsub(\vatot)$ at the actual position from its time-dependent lower bound $\hsub=\fsub\circ\hcomp$. We use the latter to place the switching thresholds.

\begin{definition}\label{def:standard-rolling-triples}
For $0<c_{\rm comp}\leq1$, a \niceword{standard rolling triple} has $\hstop(t)=\log(1+\log(2+t))$ and one of the following two forms. {In estimates we use $e^{\hstop(t)}\asymp\log t$ for $t\geq t_0$. We keep the exact factor in the wall threshold $e^{-\hstop(t)}$.} In the \emph{power-law family} one takes
\bel{eq:rates-ridge}
 \hcomp(t)=c_{\rm comp}(2+t)^{1/3},\qquad \fsub(y)=1+\frac{\sqrt y}{16n^2}.
\ee
In the \emph{logarithmic family} one fixes $\alpha,\beta>0$ and $\ell_0>\max(1,2\alpha,\beta)$, writes $\Lambda(x)=\ell_0+\log(2+x)$ and takes
\bel{eq:rates-logarithmic}
 \hcomp(t)=\frac{c_{\rm comp}\sqrt{2+t}}{\Lambda(t)^\alpha},\qquad
 \fsub(y)=1+\frac{y}{16n^2 \Lambda(y)^\beta}.
\ee
\end{definition}

\begin{lemma}[Admissibility of the power-law and logarithmic rolling triples]\label{lem:standard-rolling-triples}
The power-law triple is admissible. The logarithmic triple~\eqref{eq:rates-logarithmic} is admissible if and only if $2\alpha\geq\beta$. In both families the bounds~\eqref{eq:basic-rate-bounds}, \eqref{hsub-is-big} and~\eqref{eq:triple-bracket-decay} hold for the full range of parameters. For fixed parameters the respective formulas for the power-law and logarithmic families are
\bse
\be
 \hsub(t)=1+\frac{\sqrt{c_{\rm comp}}}{16n^2}(2+t)^{1/6},
 \qquad
 \hsub(t)\sim\frac{2^\beta c_{\rm comp}}{16n^2}\frac{\sqrt{2+t}}{(\log t)^{\alpha+\beta}} .
\ee
For fixed $s$ and polynomial upper bounds on $\Xi_{\va},\Xi_{\vS},\Xi_{\ve},R_\infty^{-1}$, the rolling parameters satisfy~\eqref{eq:rolling-parameter-bounds} for all sufficiently late starts and obey~\eqref{eq:ibis-time-rate} and~\eqref{eq:inext-admissible-rates}. Moreover, for every $m>0$ one has
\be
 \Phi_1(t)+\Phi_2(t)+r(t)=O((2+t)^{-m}),\qquad
 \frac{e^{2\hstop(t)}(1+\hstop(t))^2}{\hcomp(t)}\longrightarrow0 .
\ee
\ese
\end{lemma}
\phantomsection\label{rates:use:4229}

The power-law family satisfies all three long-time bounds in~\eqref{eq:long-time-rate-bounds}. In the logarithmic family the first holds for every $0<\eta<1/2$, the second holds exactly when $\alpha+\beta\geq1$, and the third is automatic. This follows directly from the two formulas for $\hsub$.

\begin{proof}
\noindent{\bf 1.} Both triples are smooth on the prescribed domains. In the logarithmic family the derivatives are
\be
 \del_t\hcomp=\frac{\hcomp}{2+t}\Bigl(\frac12-\frac{\alpha}{\Lambda(t)}\Bigr),\qquad
 \fsub'(y)=\frac{1}{16n^2 \Lambda(y)^\beta}
 \Bigl(1-\frac{\beta y}{(2+y)\Lambda(y)}\Bigr).
\ee
Since $\Lambda>\ell_0>\max(2\alpha,\beta)$, both derivatives are positive. Since $\Lambda>1$, the first derivative is less than $1/(2\sqrt t)$ for $t>0$. In the power-law family $\del_t\hcomp=\hcomp/(3(2+t))$ and the same upper bound holds. In both cases $\hcomp=o(\sqrt t)$ and $1\leq\fsub(y)\leq1+y/(16n^2)<y/(4n^2)$ for $y\geq8n^2$. The common wall stop rate is increasing and $o(\log t)$.

\vskip.2cm
\noindent{\bf 2.} Substitution gives the stated rates since $\Lambda(\hcomp(t))\sim\frac12\log t$ in~\eqref{eq:rates-logarithmic}. In either case $\hsub/\log t\to\infty$, proving~\eqref{hsub-is-big}. The last ratio tends to zero since $\hcomp$ dominates every power of the logarithm. Under the polynomial bounds, each logarithm in~\eqref{eq:inext-admissible-rates} is $O(\log t)$. In~\eqref{equa-Phione}--\eqref{equa-Phitwo} and in the integrand of~\eqref{eq:prescribed-spatial-radius}, every polynomial factor is absorbed by the exponential decay. Integrating a bound of order $(2+t)^{-m-1}$ gives the assertion for $r$. Thus $e^{-\hsub}\Xi_{\ve}\to0$ and $\Xi_{\va}r/(R_\infty\hsub)\to0$, proving~\eqref{eq:rolling-parameter-bounds}. The starting time may depend on the constants in the polynomial bounds.

\vskip.2cm
\noindent{\bf 3.} The moving entrance condition~\eqref{eq:triple-entrance} holds for~\eqref{eq:rates-ridge} and also for~\eqref{eq:rates-logarithmic} if $2\alpha\geq\beta$. Indeed, both $\hcomp$ and $\fsub$ are eventually concave by differentiation. In the logarithmic case their second derivatives are asymptotic to $-\hcomp(t)/(4t^2)$ and $-\beta/(16n^2y\Lambda(y)^{\beta+1})$, respectively. Beyond a fixed time $t_{\rm c}$ of concavity, the increase over $\kappa xy$ is at most $\hsub(t_{\rm c}+\kappa xy)$. We estimate this last quantity using $\fsub(y)\leq Dx$.
\bei
\item \emph{Power law.} We have $y\lesssim_D x^2$, hence $\hsub(t_{\rm c}+\kappa xy)/\fsub(x)\leq C_D\kappa^{1/6}+o(1)$.
\item \emph{Logarithmic law.} Evaluating $\fsub$ at a large multiple of $x\Lambda(x)^\beta$ gives $y\lesssim_D x\Lambda(x)^\beta$. Thus $\hsub(t_{\rm c}+\kappa xy)/\fsub(x)\leq C_D\sqrt\kappa\,\Lambda(x)^{\beta/2-\alpha}+o(1)$.
\eei
Here $x\to\infty$ at fixed $\kappa$ and $C_D$ is independent of $\kappa$. We choose $\kappa$ small and use $\hsub(t_{\rm in})\leq\fsub(x)$. For the original logarithmic family~\eqref{eq:rates-logarithmic} the restriction $2\alpha\geq\beta$ is necessary. Otherwise take $x=\hcomp(t_{\rm in})$ and $y=x\Lambda(x)^\beta$. Then $\fsub(y)\leq x$ for large $t_{\rm in}$, while for every fixed $\kappa>0$ the ratio $\hsub(t_{\rm in}+\kappa xy)/\fsub(x)$ grows like $\Lambda(x)^{\beta/2-\alpha}$.
\end{proof}

\paragraph{The moving entrance and the duration of a flight.}
To see which restrictions come from the entrance alone, take $\hcomp(t)=c(2+t)^\nu$ and $\fsub(y)=1+y^\gamma/(16n^2)$, with $0<\nu<1/2$ and $0<\gamma<1$. Then~\eqref{eq:triple-entrance} holds precisely when $\nu(1+\gamma)\leq\gamma$. Indeed $y\lesssim_D x^{1/\gamma}$ there, so concavity bounds the increase of $\hsub$ by $C_D\kappa^{\nu\gamma}x^{\nu(1+\gamma)}$. At equality we choose $\kappa$ small. Conversely, take $x=\hcomp(t_{\rm in})$ and $y$ a fixed small multiple of $x^{1/\gamma}$. If $\nu(1+\gamma)>\gamma$, the ratio of the later threshold to $\fsub(x)$ tends to infinity for every fixed $\kappa>0$.

The sufficient test~\eqref{eq:power-cutoff-rates} would also require $2\nu\gamma\leq\eta_{\rm c}\leq\nu$, excluding $\gamma>1/2$. On an interval where the radial comparisons $Y\asymp1$, $\rho^2\asymp 2+t$ and the ridge bound~\eqref{eq:geometric-ridge-bounds} hold, we can instead use the actual compression. Indeed $\vatot\fsub(\vatot)\lesssim 2+t$ and $Y\leq2\vatot\vbtot$ give $t\vbtot\gtrsim (2+t)^{\gamma/(1+\gamma)}$ at late times, while $\vatot\geq\rho$. Thus~\eqref{eq:flight-power-consequences} follows whenever $2\nu\gamma\leq\eta_{\rm c}\leq\gamma/(1+\gamma)$. This calculation concerns the flight estimate alone.

\paragraph{The time scale for the number of derivatives.}
For $1<s<2$ the simple comparison $t/\hsub(t)\lesssim (2+t)^{1/s}$ amounts at late times to $\hsub(t)\gtrsim (2+t)^{1-1/s}$. By~\eqref{eq:squeezing-global-ridge} this suffices to bound the volume exponent at the time of observation. For $\hsub(t)\asymp(2+t)^\alpha$ it requires $\alpha\geq1-1/s$. In particular the common levels below meet this test only for $s\leq6/5$, whereas $\sqrt{2+t}/(\log t)^p$ meets it for every fixed $s<2$ and $p\geq0$. The latter comparison alone gives neither admissibility nor the moving entrance estimate. For a cutoff fixed at the preceding exit, we use the ridge thickness itself in~\eqref{eq:passage-size-ridge} below.

\paragraph{Varying the ridge thickness at fixed switching levels.}
The exponent $1/6$ in the following comparison comes from composing the square root with the power $1/3$ in~\eqref{eq:rates-ridge}. It permits a comparison of different ridge thicknesses at the same switching times for a given trajectory. Whenever we invoke this choice in Parts~II and~III, we take $\hstop$ as in~\autoref{def:standard-rolling-triples} and determine $\hcomp$ from the prescribed thickness and switching level.
\bse
\bel{eq:single-ridge-law}
 \fsub(y)=1+\frac{y^\gamma}{16n^2}\quad(1/2\leq\gamma<1),
 \qquad\text{or}\qquad
 \fsub(y)=1+\frac{y}{16n^2\Lambda(y)^\beta},
\ee
\bel{eq:common-switching}
 \hsub(t)=\fsub(\hcomp(t))
 =1+\frac{\sqrt{c_{\rm comp}}\,(2+t)^{1/6}}{16n^2},
 \qquad 0<c_{\rm comp}\leq1 .
\ee
\ese
Here $\beta>0$ and $\Lambda(y)=\ell_0+\log(2+y)$ with $\ell_0>\max(1,\beta)$. For the power law, $\hcomp(t)=(c_{\rm comp}(2+t)^{1/3})^{1/(2\gamma)}$, recovering~\eqref{eq:rates-ridge} at $\gamma=1/2$. For the logarithmic thickness we use the same function of position as in~\eqref{eq:rates-logarithmic} with a different compression rate.

The logarithmic thickness in~\eqref{eq:single-ridge-law} is the same as in~\eqref{eq:rates-logarithmic}, but the time dependence is different. We verify the compatibility of the common levels at the end of this section in~\autoref{prop:common-level-compatibility} below.

\subsection{Geometry of pointed rolling developments}\label{subsec:geometry-rolling-balls}

\paragraph{Light-speed bound.}

The observer determines the centers of the spatial domains. To choose their radii we estimate causal speeds in the fixed metric
\be
g_{\ehat}= \sum_i\ehat^{*i} \otimes\ehat^{*i}, \qquad d_{\ehat}=d_{g_{\ehat}}.
\ee
The resulting speed bound involves the subdominant rate and the size of the moving frame.

\begin{lemma}[Coordinate speed of causal curves and its time integral]
For a \STabLe\ flow satisfying the fundamental rolling conditions of~\autoref{def:pointwise-rolling-regime} and the frame bound in~\eqref{equa-some-bounds}, every causal curve $t\mapsto(t,y(t))$ satisfies the \emph{light-speed bound}
\be
|\dot y(t)|_{g_{\ehat}} \leq \ell(t), \qquad \ell(t) \coloneqq n (1+\Xi_{\ve}) e^{-(n-1)\hsub(t)} .
\ee
For admissible rolling parameters~\eqref{eq:rolling-parameter-bounds}, $\ell$ is integrable on $[t_0,+\infty)$ and
\bel{int-ell}
\int_t^{+\infty} \ell(s)\,ds \lesssim e^{-\hsub(t)/2} .
\ee
\end{lemma}
\phantomsection\label{rates:use:4307}

\begin{proof}
\bse
To treat the products of dominant wall brackets, we write $W_A=e^{-2w_A\cdot\va}$. By the ridge inequality, $W_AW_B\leq e^{-4\hsub}$ for distinct walls. For $q\geq2$ distinct indices $A_1,\dots,A_q$, we deduce
\be
\prod_{j=1}^q W_{A_j} \leq e^{-2q\hsub},
\ee
by multiplying the pairwise inequalities cyclically and taking the square root.
We next consider the brackets governing causal propagation. In view of~\autoref{lem:subdom-brack}, we have
\be
 e^{2(\va^i-\vatot)}= \Bigl(\prod_{A=1}^{n-1}W_A\Bigr)\Bigl(\prod_{A=i+1}^{n}W_A\Bigr).
\ee
For $i=n$, this is a product of $n-1$ distinct brackets, and for $i=n-1$ it is a product of $n$ distinct brackets. For $i\leq n-2$, the second product contains at least \emph{two distinct} symmetry brackets, so it is bounded by $e^{-4\hsub}$. In all three cases, we obtain
\be
 e^{\va^i-\vatot} \leq e^{-(n-1)\hsub},\qquad 1\leq i\leq n.
\ee
\ese
\bse
To estimate the speed of a causal curve $t\mapsto(t,y(t))$, we write $\dot y=\sum_i c^i\ve_i$. In the billiard-time gauge~\eqref{billiard-time-gauge}, the causal condition gives
\be
 \sum_i e^{-2 \va^i}|c^i|^2 \leq\vL^2=e^{-2 \vatot},
 \qquad \sum_i |c^i|^2 \leq \max_i e^{2\va^i-2\vatot}.
\ee
Combining this estimate with the bounds on the frame, we obtain
\be
|\dot y(t)|_{g_{\ehat}}^2
= \sum_{p,i,j} P_i^p P_j^p c^i c^j
\leq \sum_{p,i} |P_i^p|^2 \sum_j |c^j|^2 \leq n^2(1+\Xi_{\ve})^2 e^{-2(n-1)\hsub(t)} = \ell(t)^2 .
\ee
Finally, by~\eqref{eq:rolling-parameter-bounds}, we have $\ell\lesssim e^{-(n-2)\hsub}$. Since $n\geq3$, $\hsub$ is nondecreasing and $e^{-\hsub/2}$ is integrable by~\eqref{hsub-is-big}, we obtain
\bel{integrable-ell}
 \int_t^\infty\ell(u)\,du\lesssim e^{-\hsub(t)/2}\int_t^\infty e^{-\hsub(u)/2}\,du
 \lesssim e^{-\hsub(t)/2}.\qedhere
\ee
\ese
\end{proof}

\paragraph{Pointed rolling developments.} Given a smooth spatial curve $\gamma:[t_0,\tmax)\to\Mcal$ and a prescribed positive decreasing radius function $r(t)$, we introduce the spatial balls and the associated spacetime domain
\be
\Mcal_t=B_{g_{\ehat}}(\gamma(t),r(t)), \qquad
\Mcal^{(n+1)}= \bigcup_{t\in[t_0,\tmax)} \{t\} \times\Mcal_t.
\ee
We require these closed balls to lie in the interior of $\Mcal$, with radii below the injectivity radius at their centers. The inequality $-r'(t)>|\dot\gamma(t)|_{g_{\ehat}}$ ensures that the balls are nested. To make the lateral boundary spacelike as well, it suffices to impose
\be
- r'(t)>\ell(t)+|\dot\gamma(t)|_{g_{\ehat}}.
\ee
Indeed, the inward speed of the boundary then exceeds the speed bound for causal curves. For a timelike observer, it suffices to impose $-r'(t)>2\ell(t)$. Under the admissibility condition~\eqref{eq:rolling-parameter-bounds}, the speed bound $\ell$ is integrable. We therefore prescribe the radius~\eqref{eq:prescribed-spatial-radius}, which takes the form
\bel{mathringR-3-value}
r(t)=3\int_t^{+ \infty} \ell(s) \, ds,
\ee
with the balls confined to the regularity radius of the reference metric. This radius is prescribed independently of the endpoint $\tmax$, which may be finite. The integral uses only the prescribed parameters.

In analogy with pointed Riemannian manifolds, we now consider spacetime developments with a distinguished observer worldline. In~\autoref{part:1} we assume that such a development exists and study its geometry near the observer. We address existence and stability in~\autoref{part:2} and the probabilistic selection of observers in~Parts~\ref{part:3} and~\ref{part:4}.

\Needspace{4\baselineskip}
\begin{definition}\label{def:rolling-region}
A \niceword{pointed rolling development} of order $\Klow\geq1$ on $[t_0,\tmax)$ consists of a spacetime development $(\Mcal^{(n+1)},g^{(n+1)})$ of the Einstein equations and a worldline $t\mapsto(t,\gamma(t))$ satisfying the following conditions.
\bei

\item The spatial domains are the balls $\Mcal_t=B_{g_{\ehat}}(\gamma(t),r(t))$ with the prescribed radius~\eqref{mathringR-3-value}.

\item The worldline is future-directed and timelike, and the prescribed radius satisfies $-r'(t)>2\ell(t)$, where $\ell$ is the upper bound on the spatial speed of causal curves.

\item In the billiard-time gauge~\eqref{billiard-time-gauge}, the pointwise rolling conditions at order $\Klow$ hold throughout the development in the sense of~\autoref{def:pointwise-rolling-regime}, with admissible rolling parameters as in~\autoref{def:admissible-rolling-parameters}. The conclusions that require the full admissibility of the triple will specify the additional conditions of~\autoref{def:rolling-triple}.
\eei
\noindent The distinguished worldline is called the \niceword{rolling observer} of the pointed rolling development.
\end{definition}
\phantomsection\label{rates:use:4382}

\paragraph{Causal pasts within the development.}

The prescribed decrease of the radius prevents any past-directed causal curve starting in the development from leaving through its lateral boundary before reaching the initial slice. Indeed, for a curve $y$ starting at an interior point $(t,y(t))$ and satisfying $|\dot y|_{g_{\ehat}}\leq\ell$ on $[s,t]$, we have
\be
\aligned
d_{\ehat}(y(s),\gamma(s)) & \leq d_{\ehat}(y(t),\gamma(t))+2 \int_s^t\ell(u) \, du
\\
&<r(t)+2 \int_s^t\ell(u) \, du <r(s),\qquad s<t.
\endaligned
\ee
If the starting point lies on the boundary, the first strict inequality becomes non-strict and the last remains strict. Applying this estimate up to a first possible contact with the lateral boundary excludes such a contact at any earlier time.

\paragraph{Limiting behavior of the observer.}

Since the spatial speed is integrable, the observer has a limiting spatial position. This point belongs to every earlier spatial domain and will be used to define a reference billiard trajectory.

\begin{proposition}[Limiting spatial position of a rolling observer]\label{prop-limit}
Consider a pointed rolling development with observer $\gamma$ on $[t_0,\tmax)$. For any $t_*\in(t_0,\tmax]$, including $t_*=+\infty$ when $\tmax=+\infty$, the observer has a spatial limit $x_*$ as $t\uparrow t_*$. If $t_*<\tmax$, then $x_*=\gamma(t_*)$. One has $x_*\in\Mcal_t$ for all $t_0\leq t<t_*$. Moreover, if a spatial curve $y:[t_0,t_*)\to\Mcal$ tends to $x_*$ and satisfies $|\dot y|_{g_{\ehat}}\leq\ell$, then one has $y(t)\in\Mcal_t$ for all $t_0\leq t<t_*$.
\end{proposition}
\phantomsection\label{rates:use:4413}

\begin{proof}
\bse
Integrating the causal speed bound, we obtain
\be
d_{\ehat}(\gamma(t),\gamma(s))\leq\int_s^t\ell(u) \, du,\qquad s\leq t.
\ee
Since $\ell$ is integrable, $\gamma$ is Cauchy as $t\uparrow t_*$. The nested balls lie in the compact initial ball, whose radius is below the injectivity radius at its center. Thus $\gamma$ converges to a point $x_*$ of the reference manifold. Letting the later time tend to $t_*$, we obtain
\be
d_{\ehat}(\gamma(t),x_*)\leq\int_t^{t_*} \ell(u) \, du\leq\tfrac13r(t).
\ee
For the curve $y$, we similarly obtain
\be
d_{\ehat}(y(t),\gamma(t))\leq d_{\ehat}(y(t),x_*)+d_{\ehat}(x_*,\gamma(t))
\leq 2 \int_t^{t_*} \ell(u) \, du\leq\tfrac23r(t).\qedhere
\ee
\ese
\end{proof}

\subsection{Spatial fluctuations and wall separation}

\paragraph{Spatial fluctuations.}

We compare the values of the basic variables across each spatial ball with their values at the fixed point $x_*$. For the exponents and the velocities the estimates involve the ratio $r(t)/R_\infty(t)$ of the spatial radius to the Gevrey radius.

\begin{proposition}[Spatial fluctuations in pointed rolling developments]\label{prop:rolling-spatial-fluctuations}
Consider a pointed rolling development and fix a spatial point $x_*$ reached by the observer at time $t_*$ or obtained as its limiting endpoint, as in~\autoref{prop-limit}. For any differentiable scalar basic variable $f$, one has, for all $t_0\leq t<t_*$ and $x\in\Mcal_t$, the \niceword{spatial fluctuation estimate}
\bel{equa-KDJ39}
 |f(t,x)-f(t,x_*)|\leq 2r(t)\sup_{\Mcal_t}\Big(\sum_i|\ehat_i(f)(t,\cdot)|^2\Big)^{1/2}.
\ee
In particular, under the rolling bounds at order $2$, for every component one has
\be
 |\va^i(t,x)-\va^i(t,x_*)|\leq 2\sqrt n\,\Xi_{\va}(t)\frac{r(t)}{R_\infty(t)},\qquad
 |\vb^i(t,x)-\vb^i(t,x_*)|\leq 2\sqrt n\,\deltab\frac{r(t)}{R_\infty(t)}.
\ee
For admissible rolling parameters these bounds are $\Obig(\Phi_1)$, uniformly in~$t_*$.
\end{proposition}
\phantomsection\label{rates:use:4454}

\begin{proof}
The two radial geodesics for $g_{\ehat}$ from $\gamma(t)$ to $x$ and $x_*$ lie in $\Mcal_t$ and have total length at most $2r(t)$. Since $\ehat$ is orthonormal with respect to $g_{\ehat}$, integrating $df$ along these geodesics gives the spatial fluctuation estimate~\eqref{equa-KDJ39}. Applying the first derivative bounds in~\eqref{equa-allbounds}, we obtain the componentwise estimates. By~\eqref{int-ell} and~\eqref{mathringR-3-value}, $r\lesssim e^{-\hsub/2}$. Since $\Xi_{\ve},\Xi_{\va}\geq1$, $\deltab<1$ and $\hstop\geq0$, both bounds are $\Obig(\Phi_1)$ by the definition~\eqref{equa-Phione} of the first-order error function.
\end{proof}

\paragraph{Billiard decomposition of a reference trajectory.}

Fix a point $(t_*,x_*)$ on the observer worldline or its limiting endpoint, as in~\autoref{prop-limit}. We call $t\mapsto\va(t,x_*)$ the \niceword{reference trajectory}. The spatial point $x_*$ belongs to every earlier domain $\Mcal_t$ but need not coincide with $\gamma(t)$ for $t<t_*$. We now divide the trajectory into intervals away from all walls and intervals associated with a single wall. The spatial fluctuation estimate~\eqref{equa-KDJ39} will allow us to use these intervals on the whole ball.

\Needspace{4\baselineskip}
\begin{definition}\label{def:billiard-decomposition}
The \niceword{billiard decomposition} of the reference trajectory $t\mapsto\va(t,x_*)$ consists of successive Kasner epochs and bounces defined by the following entrance and exit conditions.
\bse
\bei

\item Counting from the preceding exit or from $t_0$ for the first bounce, one enters a bounce against wall $A$ at the first time $t$ such that
\be
w_A\cdot\va(t,x_*)\leq \hsub(t)/3.
\ee

\item One leaves this bounce at the first subsequent time when
\be
w_A\cdot\va(t,x_*)\geq 2 \hsub(t)/3.
\ee
\eei
\ese
One sets $t_2=t_0$ and indexes the successive passages by $q\geq1$. One denotes the wall of passage $q$ by $A_q$. When both endpoints are reached, the corresponding intervals are
\be
\begin{aligned}
\relax [t_{2q},t_{2q+1}] &\qquad \text{Kasner epoch preceding passage }q,\\
\relax [t_{2q+1},t_{2q+2}] &\qquad \text{bounce against wall }A_q.
\end{aligned}
\ee
A bounce is a \niceword{gravitational bounce} if $A_q=1$ and a \niceword{symmetry bounce} if $A_q\geq2$. If the entrance condition already holds at $t_0$, the first epoch is empty, $t_3=t_2$, and the first bounce may start below the entrance level. Otherwise $t_3>t_2$ whenever the first entrance is reached.

A bounce is \emph{complete} when its exit level is reached. The \niceword{bounce counting function} is one plus the number of completed bounces, including direct passages. Thus
\be
 \qnum(t)=q\qquad\text{for }t_{2q}\leq t<t_{2q+2},\qquad q\geq1.
\ee
Only exits already observed enter this count. If the last epoch or bounce is interrupted or extends to infinity, the count remains constant until the end of the development. One extends it by $1$ before $t_0$ and by its last value beyond a finite observation interval.
\end{definition}
Continuity gives the crossing times. At a moving level, a crossing alone gives no strictly negative upper bound for the incoming normal velocity. The comparison~\eqref{eq:triple-entrance} also takes account of the preceding flight.

The entrance and exit rules determine the billiard decomposition uniquely. Since $(w_A+w_B)\cdot\va\geq 2\hsub(t)$ for $A\neq B$, at most one wall meets the entrance criterion. During a bounce against $A$ every other wall satisfies $w_B\cdot\va(t,x_*)\geq 4\hsub(t)/3$. The two distinct switching levels \emph{prevent an accumulation of switching times} on any compact interval. Indeed, the finitely many functions $w_A\cdot\va(t,x_*)/\hsub(t)$ are uniformly continuous there and one must change by at least $1/3$ during every completed bounce.
Instead of prescribing the switching levels using $\hsub(t)=\fsub(\hcomp(t))$, independently of the solution, we could have used the actual thickness $\fsub(\vatot)\geq\hsub(t)$ appearing in the ridge inequality, but this provides no benefit in the sequel.

When entering a bounce interval (after a nonempty Kasner epoch) the incoming normal derivative is only subject to the lower bound $-w_A\cdot\vb\geq-\del_t\hsub/3$, and is not necessarily positive, namely the trajectory is not necessarily incoming towards the wall. For the rates~\eqref{eq:rates-ridge} and initial scales~\eqref{eq:balanced-scales}, a positive lower bound for the incoming normal speed will follow from the preceding Kasner evolution (cf.~\autoref{cor:uniform-entry} below).

The spatial fluctuation estimates allow us to use this reference decomposition on every spatial slice of the pointed rolling development. They guarantee uniform separation from all inactive walls, even though the switching times are defined along a single trajectory. The first bound in~\eqref{eq:rolling-parameter-bounds} implies the radius condition there for sufficiently large $t$, though it need not do so at $t_0$. Indeed, $\Xi_{\va}/R_\infty\leq\Phi_{1,0}\lesssim e^{\hsub/4-2\hstop}$ by~\eqref{equa-Phitwo} and $r\lesssim e^{-\hsub/2}$ by~\eqref{integrable-ell}, so $\Xi_{\va}r/R_\infty\lesssim e^{-\hsub/4-2\hstop}$.

\begin{lemma}[Separation of inactive walls on the whole spatial ball]\label{lem:rolling-wall-separation}
Consider a pointed rolling development with reference point $x_*$ as in~\autoref{prop-limit}. Under the radius condition~\eqref{eq:rolling-parameter-bounds}, for all $t_0\leq t<t_*$ and $x\in\Mcal_t$ one has the \emph{spatial fluctuation condition}
\bel{equa-spa-flucta}
\max_{A\in\Acal} |w_A\cdot(\va(t,x) - \va(t,x_*))| \leq \hsub(t)/12.
\ee
Consequently, one has the following bounds.
\bei

\item On each Kasner epoch, one then has
\be
w_A\cdot\va(t,x)\geq \hsub(t)/4,
\qquad A\in\Acal.
\ee

\item During a bounce against the wall $A_q$, for all $B\in\Acal\setminus\{A_q\}$ one has
\be
 w_{A_q}\cdot\va(t,x)\leq 3\hsub(t)/4 \qquad\text{and}\qquad w_B\cdot\va(t,x)\geq5\hsub(t)/4.
\ee
\eei
\end{lemma}
\phantomsection\label{rates:use:4549}

\begin{proof}
Using $\sum_i|w_{Ai}|\leq n-1$, we deduce from the spatial fluctuation estimate~\eqref{equa-KDJ39} and the radius condition~\eqref{eq:rolling-parameter-bounds} that
\be
 \max_A|w_A\cdot(\va(t,x)-\va(t,x_*))|
 \leq 2\sqrt n\,(n-1)\Xi_{\va}(t)\frac{r(t)}{R_\infty(t)}\leq\frac{\hsub(t)}{12}.
\ee
On a Kasner epoch all wall heights at $x_*$ are at least $\hsub/3$. During a bounce the active height at $x_*$ is at most $2\hsub/3$ and all other heights are at least $4\hsub/3$. Subtracting $\hsub/12$ from the lower bounds and adding $\hsub/12$ to the upper bound gives the desired inequalities.
\end{proof}

\subsection{Compatibility of the rolling conditions}\label{subsec:common-rate-check}

We distinguish the restrictions needed to define the rolling regime from the estimates obtained along a solution. In particular, the lower bound for the normal velocity at a moving entrance uses~\eqref{eq:triple-entrance}, whereas the estimate for the duration of a flight uses~\eqref{eq:flight-power-consequences}.

\begin{proposition}[Admissibility and compression at common switching levels]\label{prop:common-level-compatibility}
Use~\eqref{eq:single-ridge-law}--\eqref{eq:common-switching} and the wall stop rate of~\autoref{def:standard-rolling-triples}.
\bei
\item Both thicknesses determine admissible triples satisfying~\eqref{eq:long-time-rate-bounds}. For fixed $1<s<2$ and polynomially bounded amplitudes and inverse pointwise radius,~\eqref{eq:rolling-parameter-bounds} and~\eqref{eq:inext-admissible-rates} hold for sufficiently late starts.
\item For every fixed $M>0$, the strict comparison~\eqref{eq:strict-compression-input} holds at late times for logarithmic thickness and for power thickness with $\gamma>1/2$. For $\gamma=1/2$ it holds for sufficiently small $c_{\rm comp}$ depending on $M,n$.
\item On any interval where~\eqref{eq:strict-compression} holds, the flight bounds~\eqref{eq:flight-power-consequences} hold with $\eta_{\rm c}=1/3$.
\eei
\end{proposition}
\begin{proof}
\noindent{\bf 1.} Both thicknesses increase strictly from $1$ to infinity. In the power case $\hcomp(t)=(c_{\rm comp}(2+t)^{1/3})^{1/(2\gamma)}$. In the logarithmic case take logarithms of~\eqref{eq:common-switching} and differentiate the identity to obtain
\bse
\be
 \log\hcomp(t)\sim\tfrac16\log t,\qquad
 \hcomp(t)\sim 6^{-\beta}\sqrt{c_{\rm comp}}\,(2+t)^{1/6}(\log t)^\beta ,
\ee
\be
 \frac{(2+t)\del_t\hcomp(t)}{\hcomp(t)}
 =\frac16\Bigl(1-\frac{\beta\hcomp(t)}
 {(2+\hcomp(t))\Lambda(\hcomp(t))}\Bigr)^{-1}
 \longrightarrow\tfrac16 .
\ee
\ese
The denominator is positive by the choice of $\ell_0$. These estimates give~\eqref{eq:basic-rate-bounds} and~\eqref{eq:triple-bracket-decay}. The explicit common level gives concavity,~\eqref{hsub-is-big} and~\eqref{eq:long-time-rate-bounds}. In~\eqref{eq:triple-entrance}, $\fsub(y)\gtrsim\sqrt y$ implies $y\lesssim_D x^2$. The increase over $\kappa xy$ is at most $C_D\kappa^{1/6}\sqrt x$, hence at most $\fsub(x)/2$ for a sufficiently small fixed $\kappa$. The initial level is at most $\fsub(x)$. This proves the moving entrance condition for every $\beta>0$ in the logarithmic case.

\noindent{\bf 2.} In~\eqref{equa-Phione}--\eqref{equa-Phitwo} and~\eqref{eq:prescribed-spatial-radius}, polynomial factors are absorbed by the exponential of a negative multiple of $(2+t)^{1/6}$. The integral defining $r$ has the same decay after decreasing that multiple, by the substitution $v=(2+u)^{1/6}$. Thus $\Phi_1,\Phi_2$ and $\Xi_{\va}r/R_\infty$ decay faster than every inverse power. The logarithms in~\eqref{eq:inext-admissible-rates} are $O(\log t)$. For the reverse estimate on $r$, integrate just over $[t,t+1]$ to get $\log^+(1/r(t))\lesssim 1+\hsub(t+1)$.

\noindent{\bf 3.} If $y\fsub(y)\le M(2+t)$, then $y\lesssim_M(2+t)^{2/3}$. Thus the left-hand side of~\eqref{eq:strict-compression-input} is bounded by a constant depending on $M,n$ and the fixed thickness times $\hcomp(t)(2+t)^{-1/3}$. This tends to zero except when $\gamma=1/2$, in which case the ratio equals $c_{\rm comp}$. Finally~\eqref{eq:strict-compression} bounds both $\vatot$ and $t\vbtot$ from below by a multiple of $(2+t)^{1/3}$, while $\hsub\lesssim(2+t)^{1/6}$.
\end{proof}

\paragraph{The two logarithmic choices.}
With the common levels,~\eqref{eq:power-cutoff-rates} would require both $\eta_{\rm c}\leq1/6$ and $\eta_{\rm c}\geq1/3$. It is the last assertion of~\autoref{prop:common-level-compatibility} that supplies the flight estimate under the hypotheses of~\autoref{prop:strict-compression} below. The proof of the rate comparison itself uses no estimate for the duration of a flight.

For the different compression law~\eqref{eq:rates-logarithmic}, admissibility requires $2\alpha\geq\beta$. At equality the moving entrance condition still holds, but strict compression requires attention to constants. Indeed the largest $y$ with $y\fsub(y)\le M(2+t)$ is asymptotic to $4n\sqrt{M(2+t)}\,(\tfrac12\log t)^{\beta/2}$ by substitution and monotonicity. Hence the supremum of the left-hand side of~\eqref{eq:strict-compression-input} is asymptotic to
\be
 64n\sqrt M\,2^{-\beta/2}c_{\rm comp}(\log t)^{\beta/2-\alpha}.
\ee
For $2\alpha>\beta$ this tends to zero. At equality it suffices to choose $c_{\rm comp}$ so that the limiting constant is strictly less than one for the prescribed $M$.

\paragraph{The logarithmic count and the two radii.}
Return to~\eqref{eq:common-switching}. For $\beta>2$ the count of~\autoref{cor:logarithmic-bounce-count} below gives $\qnum(t)=O((\log t)^{1+\beta/2})=o((\log t)^\beta)$. For fixed $\deltab>0$ the ratio $\deltab t/\fsub(\deltab t)$ is asymptotic to $16n^2(\log t)^\beta$. Thus~\eqref{eq:inverse-radius-factor} gives $\hder(t)\asymp(2+t)^{5/6}$ and $\sqrt{2+t}(\log t)^m=o(\deltab\hder(t))$ for each fixed $m$. At the preceding exit scale $D_q$ of~\eqref{eq:smaller-frozen-order}, the comparison for energy recovery is
\be
 \sqrt{D_q}(\log D_q)^{3\beta/2}=o(D_q^{1/s})\qquad(1<s<2).
\ee
This comparison applies also to the old cutoff in~\eqref{eq:three-frozen-cutoff-range}. The polynomial inverse radii of~\autoref{prop:energy-through-restorations} below are compatible with the spatial radius by Step~{\bf 2}. The separate restriction~\eqref{eq:matrix-radius-limit} for linear estimates can be met by reducing the variation radius by a polynomial factor when the expression in parentheses there is polynomially bounded. It does not impose that reduction on the nonlinear energy radius. None of these rate comparisons implies the bound on incoming derivatives in~\eqref{eq:observed-speed-profile} or the probabilistic selection of centers in Parts~\ref{part:3} and~\ref{part:4}.

For $n=3$ the summation in~\eqref{eq:log-cone-sum} uses $\beta>2$ and a separate bound on the angular density. The stronger local condition~\eqref{eq:three-local-count} is used only for the corresponding estimate on the initial sequence of entrances. Indeed, replacing $\mathcal V(D)$ there by $\log D$ and using $n_D\lesssim(\log D)^{\beta/2}$ gives an upper bound of order $(\log D)^{(\beta-1)/2}$ for fixed $\xi_L>0$ at late scales. This does not imply the required smallness for $\beta>2$. The continuation argument uses~\eqref{eq:observed-speed-profile} directly.

\section{Free dynamics and single-wall localized variables}
\label{sec:approximations}

\subsection{Kasner epochs}

We have divided pointwise rolling developments into Kasner epochs $[t_{2q},t_{2q+1}]$ and bounces $[t_{2q+1},t_{2q+2}]$ according to features of~$\va$ at a reference point~$x_*$.
We now compare the Einstein evolution to reference free motion and single-wall solutions based on the data at the start of each interval.  Along the way we introduce localized \STabLe{} variables that are approximately constant during bounces.

In a Kasner epoch, dominant wall brackets are well-controlled. The \STabLe\ evolution equations \eqref{Edom}--\eqref{Tdom} can be further simplified to
\bel{Kasner-epoch-evol}
\aligned
\Sscr_i{}^j & = \del_t \vS_i{}^j + \term^1_2, \qquad
& \Tscr^k{}_{ij} & = \del_t \vT^k{}_{ij} + \term^1_2, \qquad
\\
\Ascr^i & = \del_t \va^i - \vb^i, \qquad
& \Bscr^i & = \del_t \vb^i + \term^1_2, \qquad
& \Escr_j & = \del_t \ve_j + \smallsum_i \term^1_1 \ve_i .
\endaligned
\ee
We define first a solution of the system in which all $\term$ terms are removed.

\Needspace{4\baselineskip}
\begin{definition}\label{def:frozen-Kasner}
Consider a Kasner epoch $[t_{2q},t_{2q+1}]$ away from all walls, in a pointed rolling development satisfying the rolling bounds at order $2$ with admissible rolling parameters (\autoref{def:admissible-rolling-parameters}). The \niceword{locally frozen solution}, by definition, is
\be
\aligned
\vS^{\rm fro}{}_i{}^j(t,x) = \vS_i{}^j(t_{2q}, x), \qquad
\vT_{\rm fro}{}^i{}_{jk}(t,x) = \vT^i{}_{jk}(t_{2q}, x), \qquad
\vb_{\rm fro}^i(t,x) = \vb^i(t_{2q}, x), \\
\va_{\rm fro}^i(t,x) = \va^i(t_{2q},x) + (t-t_{2q}) \vb^i(t_{2q}, x), \qquad
\ve^{\rm fro}_i(t,x) = \ve_i(t_{2q}, x),
\endaligned
\ee
where the \emph{entrance data} at the time $t_{2q}$ depend on $x$ and only $\va^i_{\rm fro}$ depends on time.
\end{definition}

\begin{proposition}[Approximation by the frozen Kasner evolution]\label{prop:far-wall}
Consider a Kasner epoch $[t_{2q},t_{2q+1}]$ away from all walls, in a pointed rolling development satisfying the rolling bounds at order~$2$ with admissible rolling parameters (\autoref{def:admissible-rolling-parameters}). At each point $(t,x)$ during this epoch and for all $i,j,k$, one has the \niceword{affine approximation estimate}
\bel{equa-515}
\aligned
\max \Bigl( |\vS_i{}^j - \vS^{\rm fro}{}_i{}^j|, |\vT^i{}_{jk} - \vT_{\rm fro}{}^i{}_{jk}|,
|\vb^i - \vb_{\rm fro}^i| \Bigr)
& \lesssim \int_{t_{2q}}^t \Phi_2(s) \, ds
\\
 |\ve_i-\ve_i^{\rm fro}|_{g_{\ehat}}
 \lesssim_n\int_{t_{2q}}^t \Xi_{\ve}(s)\Phi_1(s)\,ds,
\qquad
 \big| \va^i - \va_{\rm fro}^i \big| & \lesssim \int_{t_{2q}}^t(t-s)\Phi_2(s) \, ds.
\endaligned
\ee
\end{proposition}

\begin{proof}
\bse
By~\autoref{lem:rolling-wall-separation}, throughout the portion of the development under consideration, we have
\be
w_A\cdot\va\geq \hsub/4,
\qquad
e^{-2w_A\cdot\va} \leq e^{- \hsub/2}.
\ee
From the evolution equations in~\autoref{subsec:equations-dominant}, we deduce
\be
|\del_t \vb^i| + |\del_t \vS_i{}^j| + |\del_t \vT^i{}_{jk}| = |\term^1_2| \lesssim \Phi_2,
\qquad
|\del_t\ve_i|_{g_{\ehat}}\lesssim_n \Xi_{\ve}\Phi_1.
\ee
Indeed, all dominant sources contain at least one dominant bracket and the other terms contain products of brackets. The frame equation also contains a vector $\ve_i$ of norm at most $\sqrt n(1+\Xi_{\ve})$. Since the spatial domains are nested, we can integrate along the fixed spatial point $x$ from $t_{2q}$ to $t$. Integrating once for the shear, torsion, velocity and frame, and twice for the exponents by $\del_t \va= \vb$, gives the desired estimates.
\ese
\end{proof}

\subsection{Single-wall dynamics and localized metric variables}

\paragraph{Notation for neglected terms.}

Consider a bounce interval $[t_{2q+1},t_{2q+2}]$ associated with a wall $A$. We can simplify \eqref{Edom}--\eqref{Tdom} by keeping only terms that involve~$e^{-2 \,w_A\cdot\va}$. In analogy with \autoref{def:difford-3}, it is convenient to also introduce a notation that allows us to condense all terms involving other exponential factors than~$e^{-2 \,w_A\cdot\va}$.

\begin{definition}
For each wall $A$, one denotes by $\term^{\neq A}_m$ a sum of \niceword{terms with an inactive wall bracket} of differential order $m$ in the sense of~\autoref{def:difford-3}. That is, $\term^{\neq A}_m$ is a sum of terms, each of which is the product of a monomial of differential order~$m$ in the basic variables (excluding the zero-th order variables without derivatives) multiplied by one or more dominant wall brackets, such that the dominant wall brackets \emph{are not all} $e^{-2 \,w_A\cdot\va}$.
\end{definition}

We denote the \niceword{spatial supremum of the dominant brackets} by
\bel{eq:dominant-bracket-supremum}
 M(t)\coloneqq\sup_{x\in\Mcal_t}\max_{B\in\Acal}W_B(t,x).
\ee
The nonnegative wall heights give $M\leq1$. We retain $M$ in estimates used to establish this sign condition. During a bounce against $A$, the wall separation of~\autoref{lem:rolling-wall-separation} gives $W_B\leq e^{-5\hsub/2}$ for $B\neq A$. Every subdominant bracket contains two distinct dominant factors by~\autoref{lem:subdom-brack}. Their product is at most $e^{-4\hsub}$ by the ridge inequality, and all remaining factors are bounded by one. Thus, for the discarded terms in the constraint and evolution equations, we obtain
\bel{equa-err-fc}
 |\term^{\neq A}_j|\lesssim_n e^{-5\hsub/2}\Phi_{j,0}\leq e^{-2\hsub}\Phi_j\leq\Phi_j,\qquad j=1,2.
\ee
Indeed, the monomials of differential order $j$ are bounded by $C_n\Phi_{j,0}$ by~\eqref{equa-allbounds} and the change of frame in~\eqref{equa-Phione}--\eqref{equa-Phitwo}. In the frame equation, estimating the vector multiplying the scalar coefficient $\term^{\neq A}_1$ in $g_{\ehat}$ introduces a further factor $C_n\Xi_{\ve}$. We use the same functions $\Phi_1,\Phi_2$ as on Kasner epochs. In the pointwise bounds below, every contribution $\Phi_j$ from a discarded term still carries the factor $e^{-2\hsub}$ in~\eqref{equa-err-fc}. We display this gain in the integral estimates.

\paragraph{Evolution operators near a gravitational wall.}

We treat first the gravitational wall $A=1$.  Recall that $e^{-2 \,w_A\cdot\va}= \wtot{n-1,n}{1}$ and $C_A = \frac{1}{2} \vT^1{}_{(n-1)n}$.
The evolution operators are
\be
\aligned
\Sscr_i{}^j
& = \del_t \vS_i{}^j
+ 2C_A e^{-2 \,w_A\cdot\va} \delta_{i<j} \mathcal T_i{}^j + \mathcal D_i{}^j ( 2 C_A e^{-2 \,w_A\cdot\va} )
+ \term^{\neq A}_2,
\\
\Tscr^k{}_{ij}
& = \del_t \vT^k{}_{ij} + \term^{\neq A}_2,
\\
\Ascr & = \del_t \va - \vb,
\\
\Bscr & = \del_t \vb - 2 C_A^2 e^{-2 \,w_A\cdot\va} w_A + \term^{\neq A}_2,
\\
\Escr_j & = \del_t \ve_j + \smallsum_i\term^{\neq A}_1\ve_i,
\endaligned
\ee
where the shear evolution operator involves the differential operators
\bel{Tij-Dij}
\aligned
\mathcal T_i{}^j\coloneqq {} &-\delta_{i1} \vT^j{}_{(n-1)n}
+ \delta_{j(n-1)}(\vT^1{}_{in}+ \delta_{i1} \vT_n)
-\delta_{jn}(\vT^1{}_{i(n-1)}+ \delta_{i1} \vT_{n-1}),\\
\mathcal D_i{}^j\coloneqq {} & \delta_{i1}(\delta_{j(n-1)} \ve_n-\delta_{jn} \ve_{n-1}) .
\endaligned
\ee

\paragraph{Equations near a symmetry wall.}

We turn to a symmetry wall $A=m$ with $2 \leq m\leq n$.  Observe that $e^{-2 \,w_m\cdot\va}= \wt{m-1}{m}$ and $C_A= \frac{1}{2} \vS_{m-1}{}^m$. The relevant operators are now
\be
\aligned
\Sscr_i{}^j
& = \del_t \vS_i{}^j - 2C_A e^{-2 \,w_A\cdot\va} \delta_{i<j} \bigl( \delta_{im} \vS_{m-1}{}^j - \delta_{j(m-1)} \vS_i{}^m \bigr) + \term^{\neq A}_2,
\\
\Tscr^k{}_{ij}
& = \del_t \vT^k{}_{ij} + 2C_A e^{-2 \,w_A\cdot\va} \bigl( \delta_{im} \vT^k{}_{j(m-1)} - \delta_{jm} \vT^k{}_{i(m-1)} + \delta_{k(m-1)} \vT^m{}_{ij} \bigr) \\
& \quad\,
+ \delta_{k(m-1)} (\delta_{mi} \ve_j - \delta_{mj} \ve_i)\bigl(2C_A e^{-2 \,w_A\cdot\va} \bigr) + \term^{\neq A}_2,
\\
\Ascr & = \del_t \va - \vb,
\\
\Bscr & = \del_t \vb - 2 C_A^2 e^{-2 \,w_A\cdot\va} w_A + \term^{\neq A}_2,
\\
\Escr_j & = \del_t \ve_j - 2 C_A e^{-2 \,w_A\cdot\va} \delta_{jm} \ve_{m-1} + \smallsum_i\term^{\neq A}_1\ve_i .
\endaligned
\ee

\paragraph{Variation of the wall coefficients.}

As in the time intervals away from walls, we now seek an explicit \emph{locally frozen solution} defined in the time interval $[t_{2q+1},t_{2q+2}]$, for the single-wall equations in which all $\term^{\neq A}$ terms are removed.  The resulting system features a \emph{triangular structure}, whereby the coefficient~$C_A$ is solved first, then $\va,\vb$ then, in \autoref{subsec:single-wall-ST}, the shear, torsion and frame (other than $C_A$~itself).

\Needspace{4\baselineskip}
\begin{proposition}[Lower bound and slow variation of the active wall coefficient]\label{prop:rolling-wall-coefficient}
Consider a bounce starting at $t_{2q+1}$ on the reference trajectory at $x_*$, under the rolling bounds at order~$2$ with admissible rolling parameters.  At any time reached during this bounce against wall $A$, one has
\be
 |C_A| \geq e^{- \hstop}, \qquad |\del_t C_A|\lesssim_n e^{-2\hsub(t)}\Phi_2(t) .
\ee
\end{proposition}
The inverse bound applies only to the coefficient selected by the wall alternative.

\begin{proof}
By~\autoref{lem:rolling-wall-separation}, $A$ is the unique wall of smallest height throughout the bounce. If $w_B\cdot\va\leq\fsub(\vatot)$, the ridge inequality gives $w_D\cdot\va\geq\fsub(\vatot)$ for every $D\neq B$. Thus the first wall condition of~\autoref{def:pointwise-rolling-regime} selects $A$, and the second applies to every wall. In either case $|C_A|\geq e^{-\hstop}$. For the gravitational wall we use $\Tscr^1{}_{(n-1)n}=0$, and for a symmetry wall $m$ we use $\Sscr_{m-1}{}^m=0$. In each equation the active terms vanish, so the estimate for $\del_t C_A$ follows from~\eqref{equa-err-fc}.
\end{proof}

\paragraph{Single-wall solutions.}

The indexed times $t_{2q+1},t_{2q+2}$ refer to the finite endpoints of a bounce interval. The time $t_\diamond$ in the single-wall profile below denotes its \emph{turning time}, and superscripts $\pm$ on reference velocities denote asymptotic incoming and outgoing states. Recall that we identify the wall one-forms and vectors using the Lorentzian metric $G$, so that for instance we write $G(w_A,w_A)= 2$.

\begin{lemma}[Explicit position and velocity for a single wall]\label{lem:single-wall-sol}
The \niceword{single wall billiard} where one only keeps one wall $A$ with constant coefficient $C_A\neq0$, namely
\be
\del_t\va= \vb, \qquad \del_t\vb= 2C_A^2e^{-2w_A\cdot\va}w_A,
\ee
admits explicit \emph{locally frozen solutions} denoted by $(\va_{\rm fro},\vb_{\rm fro})$, given by
\bel{va-vb-single-wall}
\aligned
\va_{\rm fro} & = \va_\diamond + t\vb_\diamond + \frac{1}{2} \Bigl( \log\cosh(\mu_\diamond(t- t_\diamond)) + \log(2|C_A|/\mu_\diamond) \Bigr) w_A,
\\
\vb_{\rm fro} & = \vb_\diamond + \frac{1}{2} \mu_\diamond\tanh(\mu_\diamond(t- t_\diamond))w_A,
\endaligned
\ee
where $w_A\cdot\va_\diamond= w_A\cdot\vb_\diamond=0$ and $\mu_\diamond>0$. Writing $(\va,\vb)=(\va_{\rm fro},\vb_{\rm fro})$, one has
\bel{mu-tau-params}
 \mu_\diamond^2 =(w_A\cdot\vb)^2 + 4 C_A^2 e^{-2 \,w_A\cdot\va},\qquad t_\diamond =t - \frac{1}{\mu_\diamond} \arcsinh\bigl((w_A\cdot\vb) e^{w_A\cdot\va} / (2|C_A|)\bigr) .
\ee
If the single-wall Hamiltonian constraint $G(\vb,\vb)+2C_A^2 e^{-2\,w_A\cdot\va}=0$ is imposed, then $G(\vb_\diamond,\vb_\diamond)+ \mu_\diamond^2/2=0$.
\end{lemma}

\begin{proof}
Since $G(w_A,w_A)= 2$ under our identification by $G$, the normal variable $z= w_A\cdot\va$ satisfies $\del_t z = w_A\cdot\vb$ and $\del_t^2 z =4C_A^2e^{-2z}$. The latter equation has the positive first integral $\mu_\diamond^2=(\del_t z)^2 +4C_A^2e^{-2z}$. The transverse part of the profile is therefore given by
\be
\aligned
z & = \log\Big(\frac{2|C_A|}{\mu_\diamond} \cosh(\mu_\diamond(t- t_\diamond))\Big),
\qquad
\del_t z = \mu_\diamond\tanh(\mu_\diamond(t- t_\diamond)),
\\
\del_t^2 z & = \mu_\diamond^2 / \cosh(\mu_\diamond(t- t_\diamond))^2 = 4C_A^2 e^{-2z} .
\endaligned
\ee
On the other hand, the tangential velocity is constant. Hence the profile is the general solution of both evolution equations. Substituting into the Hamiltonian constraint gives the stated relation.
\end{proof}

\paragraph{Primitive of the active wall bracket.}
On a bounce interval we adjust the variables to remove the contributions of the active wall $A$ from their evolution equations.
Motivated by the smallness of $\del_tC_A$ in \autoref{prop:rolling-wall-coefficient}, with $W_A=e^{-2w_A\cdot\va}$, we introduce the
\niceword{normalized normal velocity} (for the wall $A$)
\be
\widetilde\vb_A\coloneqq\frac{w_A\cdot\vb}{2C_A}.
\ee
We recall that $|C_A| \geq e^{-\hstop}$ throughout the bounce. In the single-wall equations, the contribution of the active wall to the shear, torsion, and frame equations can be integrated using the primitive $\widetilde\vb_A$ of $2C_A W_A$. In the full equations, we write
\be
\del_t \vb= 2C_A^2W_A w_A+ \term^{\neq A}_2, \qquad |\term^{\neq A}_2|\lesssim_n \Phi_2(t).
\ee
The defect in this primitive is estimated as follows.

\begin{lemma}[Primitive of the active wall bracket]\label{lem:local-wall-primitive}
Under the assumptions of \autoref{prop:rolling-wall-coefficient}, the function $\widetilde\vb_A$ satisfies
\be
 d_A\coloneqq\del_t \widetilde\vb_A-2C_AW_A = \frac{w_A\cdot\del_t\vb-4C_A^2W_A}{2C_A}-\frac{\widetilde\vb_A}{C_A} \del_t C_A,\qquad |d_A|\lesssim_n e^{\hstop}(1+|\widetilde\vb_A|)\Phi_2(t).
\ee
In the single-wall equations one has $d_A=0$.
\end{lemma}

\begin{proof}
The velocity equation and the identity $G(w_A,w_A)= 2$ yield $\del_t(w_A\cdot\vb)=4C_A^2W_A+w_A\cdot\term^{\neq A}_2$. Differentiating $\widetilde\vb_A= w_A\cdot\vb/(2C_A)$ gives the identity, and the two estimates on $C_A$ in \autoref{prop:rolling-wall-coefficient} give the desired bound.
\end{proof}

\paragraph{Localized metric exponents and velocities.}

The quantities $(\mu_\diamond,t_\diamond)$ in~\eqref{mu-tau-params} are \emph{integrals of motion} for the single-wall billiard. Instead of relying on the turning time, we prefer to use variables approximating the incoming and outgoing metric exponents and velocities, defined as follows.
The projector onto wall $A$ and the reflection in this wall are given by
\bel{PA-RA-expr}
P_A V=V-\frac12(w_A\cdot V)w_A,\qquad R_A V=V-(w_A\cdot V)w_A .
\ee
For every vector~$V$ we have $w_A\cdot(P_A V) = 0$ and $w_A\cdot(R_A V)=-w_A\cdot V$.

\begin{definition}\label{def:local-trajectories}
The \niceword{localized metric exponents and velocities} near the wall $A$ are
\be
\va^{\pm} \coloneqq P_A \va+ \frac12 \bigl(\pm X+ \log(|C_A|/\mu)\bigr)w_A, \qquad
\vb^{\pm} \coloneqq P_A \vb \pm\frac12 \mu w_A,
\ee
with the notation
\bel{eq:local-normal-speed-amplitude}
\mu\coloneqq\sqrt{(w_A\cdot\vb)^2+4C_A^2W_A},\qquad X\coloneqq\arcsinh\big((w_A\cdot\vb)/(2|C_A|W_A^{1/2})\big).
\ee
\end{definition}

\begin{proposition}[Evolution and matching of the incoming and outgoing trajectories]\label{prop:local-trajectories}
Under the assumptions of \autoref{prop:rolling-wall-coefficient}, one has
\be
 |\del_t\mu|+|\del_t\vb^\pm|\lesssim_n\Phi_2(t),\qquad |\del_t\va^\pm-\vb^\pm|\lesssim_n(\mu^{-1}+e^{\hstop})\Phi_2(t).
\ee
On the incoming side for $w_A\cdot\vb\leq0$ (respectively, the outgoing side for $w_A\cdot\vb\geq0$), the localized variables satisfy
\be
 |\va^- -\va|\lesssim_n\log(1+e^{-2|X|}),\qquad |\vb^- -\vb|\lesssim_n |C_A|e^{-w_A\cdot\va}
\ee
(respectively, the same inequalities with the superscript $+$). Moreover, one has
\be
 \vb^+ = R_A \vb^- = \vb^- - (w_A\cdot\vb^-)w_A .
\ee
In particular, for the single-wall solution of \autoref{lem:single-wall-sol}, both $\vb^{\pm}$ and $\va^{\pm}-t\vb^{\pm}$ are constant.
\end{proposition}
The logarithmic derivative of $C_A$ costs at most $e^{\hstop}$ times the derivative of $C_A$. We keep the factor $\mu^{-1}$ separate.

Observe that these variables are defined \emph{even at} $w_A\cdot\vb=0$. The matching estimates do not require a turning time for the Einstein trajectory; for a small normal velocity, however, the error in the metric exponents at the end-points $t_{2q+1},t_{2q+2}$ need not be small. We will not assume a uniform lower bound on $\mu$ in this section.

\begin{proof}
\bse
\noindent{\bf 1. \it Evolution.}
From the normal equations $\del_t(w_A\cdot\va)= w_A\cdot\vb$ and $\del_t(w_A\cdot\vb)=4C_A^2W_A+w_A\cdot\term^{\neq A}_2$,
as well as $\del_t C_A= \term^{\neq A}_2$, we obtain
\bel{delt-mu-X}
\aligned
 \del_t\mu&= \frac{(w_A\cdot\vb)}{\mu}(\del_t (w_A\cdot\vb)-4C_A^2W_A)+ \frac{4C_AW_A}{\mu} \del_t C_A,\\
 \del_t X&= \mu+ \frac{\del_t (w_A\cdot\vb)-4C_A^2W_A}{\mu}-\frac{(w_A\cdot\vb)}{\mu C_A} \del_t C_A.
\endaligned
\ee
Since $2|C_A|\sqrt{W_A}\leq\mu$ and $w_A\cdot\va\geq0$, we have $4|C_A|W_A/\mu\leq2\sqrt{W_A}\leq2$. Together with $|w_A\cdot\vb|\leq\mu$, this bounds $|\del_t\mu|$ even at the turn. We also obtain
\be
 \del_t\vb^\pm = P_A\term^{\neq A}_2\pm\frac12(\del_t\mu)w_A,\qquad \del_t\va^\pm-\vb^\pm = \frac12 \big(\pm(\del_t X-\mu)+ \del_t C_A/C_A-\del_t\mu/\mu\big)w_A.
\ee
This proves the evolution estimates.
\ese

\vskip.2cm
\noindent{\bf 2. \it Matching.}
The differences $\va^\pm-\va$ and $\vb^\pm-\vb$ are parallel to $w_A$ hence it suffices to control their $w_A$~component.
The identity $e^{w_A\cdot\va}=(2|C_A|/\mu)\cosh X$ gives
\be
 w_A\cdot(\va^\pm-\va)=-\log(1+e^{\mp2X}),\qquad
 \vb^\pm-\vb=\frac12(\pm\mu-w_A\cdot\vb)w_A.
\ee
With the sign chosen according to the side of the bounce, $0\leq\mu-|w_A\cdot\vb|\leq2|C_A|e^{-w_A\cdot\va}$, which gives the first two estimates. Since $w_A\cdot\vb^-=-\mu$ and $\vb^+-\vb^-= \mu w_A$, we also obtain the reflection identity.
\end{proof}

\subsection{Single-wall dynamics and localized shear and torsion}
\label{subsec:single-wall-ST}

\paragraph{Gravitational bounces.}

We proceed to introduce localized frame, shear and torsion variables, in terms of the normalized normal velocity~$\widetilde\vb_A$, and to bound their evolution.  Some bounds involve spatial derivatives of the error term~$d_A$ introduced in \autoref{lem:local-wall-primitive} and are not controlled by the rolling bounds at order~$2$; we estimate them in Sections~\ref{sec:linear-higher-order-estimates} and~\ref{sec:successive-wall-encounters}.

During a gravitational bounce the evolution of the torsion $\vT$ and the frame $\ve$ is small, while the shear equation contains terms involving the active wall bracket and its spatial derivatives. In order to analyze these terms, we recall the linear combinations $\mathcal T_i{}^j$ and $\mathcal D_i{}^j$ of torsion scalars and of frame vectors, respectively, given in~\eqref{Tij-Dij}.  The latter is seen as a first order spatial derivative operator.  Both of them vanish for $2\leq i<j\leq n-2$.

\begin{definition}\label{def:local-gravity}
The \niceword{localized variables near a gravitational wall} are $\va^\pm,\vb^\pm$ and
\be
 (\vS_i{}^j)^{\loc} \coloneqq\vS_i{}^j+ \widetilde\vb_1\mathcal T_i{}^j+ \mathcal D_i{}^j(\widetilde\vb_1),\qquad i<j,
\ee
together with the original torsion scalars $\vT^k{}_{ij}$ and frame vectors $\ve_i$.
Localized shear scalars with $2\leq i<j\leq n-2$ are equal to shear scalars.
\end{definition}

\begin{proposition}[A cancellation in the gravitational shear equations]\label{prop:local-gravity}
Under the assumptions of \autoref{prop:rolling-wall-coefficient} near the gravitational wall $A=1$, the shear scalars that are unaffected by localization, as well as the torsions and frame components, have small evolution, in the sense that
\bel{gravi-dtTe}
\aligned
 \max_{2\leq i<j\leq n-2}|\del_t\vS_i{}^j|+\max_{i,j,k}|\del_t\vT^k{}_{ij}|&\lesssim_n\Phi_2(t),\\
 \max_i|\del_t\ve_i|_{g_{\ehat}}&\lesssim_n \Xi_{\ve}\Phi_1(t),
\endaligned
\ee
while the localized shear satisfies
\be
\aligned
 \del_t(\vS_i{}^j)^{\loc}
 &=d_1\mathcal T_i{}^j+ \widetilde\vb_1\del_t\mathcal T_i{}^j
 + \mathcal D_i{}^j(d_1)+[\del_t,\mathcal D_i{}^j](\widetilde\vb_1) + \term^{\neq 1}_2,\\
 \bigl|\del_t(\vS_i{}^j)^{\loc}-\mathcal D_i{}^j(d_1)\bigr|
 & \lesssim_n \Xi_{\vS}e^{-2\hsub-2\hstop}\Phi_2,
\endaligned
\ee
for $1\leq i<j\leq n$.
In particular, when only the active wall is kept in the evolution equations, the localized shear is constant in time.
\end{proposition}

\begin{proof}
We use the dominant evolution equations of~\autoref{subsec:equations-dominant} in the billiard-time gauge. The frame and torsion equations~\eqref{Edom} and~\eqref{Tdom}, as well as the shear equation~\eqref{Sdom} with $2\leq i<j\leq n-2$, contain only symmetry walls in their dominant terms.
For general $1\leq i<j\leq n$, write the shear equation~\eqref{Sdom} as
\be
\del_t\vS_i{}^j=-2C_1W_1\mathcal T_i{}^j-\mathcal D_i{}^j(2C_1W_1)+ \term^{\neq 1}_2 .
\ee
Using \autoref{lem:local-wall-primitive} gives the stated time derivative of $(\vS_i{}^j)^{\loc}$.
By~\eqref{Edom} and~\eqref{equa-err-fc}, the coefficients of $[\del_t,\mathcal D_i{}^j]$ in the moving frame have size $\Obig_n(e^{-5\hsub/2}\Phi_{1,0})$. The bounds~\eqref{equa-allbounds} and $|C_1|\geq e^{-\hstop}$ give $|\widetilde\vb_1|\lesssim_n e^{\hstop}$ and $|\ve_k(\widetilde\vb_1)|\lesssim_n\Xi_{\vS}e^{2\hstop}\Phi_{1,0}$, since $\Xi_{\ve}/R_\infty\leq\Phi_{1,0}$. Applying~\eqref{equa-err-fc} to $\del_t\mathcal T_i{}^j$, $\del_t C_1$ and the velocity remainder in~\autoref{lem:local-wall-primitive}, we bound all terms except $\mathcal D_i{}^j(d_1)$ by $C_n\Xi_{\vS} e^{2\hstop-5\hsub/2}\Phi_{2,0}$.
In the single-wall equations, all discarded terms vanish, $d_1=0$, and the torsion and frame variables are constant.
\end{proof}

\paragraph{Symmetry bounces.}

For a symmetry wall $A=m$, $2 \leq m\leq n$, we eliminate the terms proportional to $W_m$ in the frame and shear equations by a \emph{triangular change of variables}. We define the localized torsion by taking commutators of the localized frame.

\begin{definition}\label{def:local-symmetry}
The \niceword{localized variables near a symmetry wall} $A=m$ are $\va^\pm,\vb^\pm$ and
\be
 \ve_i^{\loc} \coloneqq\ve_i-\delta_{im} \widetilde\vb_m\ve_{m-1},\qquad (\vS_i{}^j)^{\loc} \coloneqq\vS_i{}^j-\widetilde\vb_m(\delta_{im} \vS_{m-1}{}^j-\delta_{j(m-1)} \vS_i{}^m),\qquad i<j,
\ee
together with the torsion scalars $(\vT^k{}_{ij})^{\loc}$ defined by
\be
 [\ve_i^{\loc},\ve_j^{\loc}]= \sum_k(\vT^k{}_{ij})^{\loc} \ve_k^{\loc} .
\ee
\end{definition}

\begin{lemma}[Torsion of the localized frame]\label{lem:local-symmetry-torsion}
For the Einstein solution, the localized torsion scalars are explicitly given by
\be
\aligned
 (\vT^k{}_{ij})^{\loc}
 &= \vT^k{}_{ij}+ \widetilde\vb_m\big(\delta_{im} \vT^k{}_{j(m-1)}-\delta_{jm} \vT^k{}_{i(m-1)}+ \delta_{k(m-1)} \vT^m{}_{ij} \big)\\
 & \quad+ \delta_{k(m-1)} \widetilde\vb_m^2 \big(\delta_{im} \vT^m{}_{j(m-1)}-\delta_{jm} \vT^m{}_{i(m-1)} \big)
\\
 &\quad + \delta_{k(m-1)}(\delta_{im} \ve_j(\widetilde\vb_m)-\delta_{jm} \ve_i(\widetilde\vb_m)).
\endaligned
\ee
\end{lemma}

\begin{proof} Using the commutator identity \eqref{Cscr}, we have
\be
 [\ve_i^{\loc},\ve_j^{\loc}] = \sum_k\big(\vT^k{}_{ij}+ \widetilde\vb_m(\delta_{im} \vT^k{}_{j(m-1)}-\delta_{jm} \vT^k{}_{i(m-1)})\big)\ve_k +(\delta_{im} \ve_j(\widetilde\vb_m)-\delta_{jm} \ve_i(\widetilde\vb_m))\ve_{m-1}.
\ee
We substitute $\ve_k= \ve_k^{\loc}+ \delta_{km} \widetilde\vb_m\ve_{m-1}^{\loc}$ and collect the coefficients of the localized frame. In particular, the quadratic term in~$\widetilde\vb_m$ arises from expressing the commutator in this frame, rather than in the original one.
\end{proof}

\begin{proposition}[Cancellation in the symmetry wall equations]\label{prop:local-symmetry}
Under the assumptions of \autoref{prop:rolling-wall-coefficient},
the frame, shear and torsion components that are not affected by localization have small evolution
\bel{sym-dtSTe}
\aligned
\max_{i<j,i\neq m,j\neq m-1} |\del_t \vS_i{}^j| & \lesssim_n \Phi_2(t),\\
\max_{i\neq m,j\neq m,k\neq m-1}|\del_t \vT^k{}_{ij}| & \lesssim_n \Phi_2(t),\\
\max_{i\neq m}|\del_t \ve_i|_{g_{\ehat}} & \lesssim_n \Xi_{\ve}\Phi_1(t).
\endaligned
\ee
The localized frame and shear satisfy
\be
\aligned
\max_i|\del_t\ve_i^{\loc}|_{g_{\ehat}}
& \lesssim_n \Xi_{\ve}\big((1+|\widetilde\vb_m|)\Phi_1(t)+|d_m|\big),
\\
\max_{i<j}|\del_t(\vS_i{}^j)^{\loc}|
& \lesssim_n (1+|\widetilde\vb_m|)\Phi_2(t)+ \Xi_{\vS}|d_m|,
\endaligned
\ee
while the localized torsion satisfies
\be
\aligned
\sum_k\del_t(\vT^k{}_{ij})^{\loc} \ve_k^{\loc}
&=[\del_t\ve_i^{\loc},\ve_j^{\loc}]+[\ve_i^{\loc},\del_t\ve_j^{\loc}]
-\sum_k(\vT^k{}_{ij})^{\loc} \del_t\ve_k^{\loc}.
\endaligned
\ee
In particular, when only the active symmetry wall is kept in the evolution equations, the localized frame, shear, and torsion are constant in time.
\end{proposition}
On returning to the original torsion, a derivative still acts on the incoming coefficient.

\begin{proof}
\bse
We consider the symmetry wall brackets appearing in dominant evolution equations of~\autoref{subsec:equations-dominant}.  The two symmetry brackets in the shear equation have labels $i$ and $j+1$. In the torsion equation~\eqref{Tdom} the possible labels are $i$, $j$ and $k+1$, including the terms in which a spatial derivative acts on a bracket.  In the frame equation~\eqref{Edom} it occurs only for $i=m$.  Thus, the evolution of components in~\eqref{sym-dtSTe} only feature inactive exponentials, whence the bounds. We measure the frame error in $g_{\ehat}$ using the order-zero frame bound in~\eqref{equa-allbounds}.

For the frame and shear, the dominant equations read
\bel{deltvei-sym-wall}
 \del_t\ve_i= \delta_{im} \,2C_mW_m\ve_{m-1}+\term^{\neq m}_1,\qquad \del_t\vS_i{}^j= 2C_mW_m(\delta_{im} \vS_{m-1}{}^j-\delta_{j(m-1)} \vS_i{}^m)+\term^{\neq m}_2,
\ee
with $|\term^{\neq m}_1|_{g_{\ehat}} \lesssim_n\Xi_{\ve}\Phi_1$ and $|\term^{\neq m}_2|\lesssim\Phi_2$. Since $i<j$, the shear components in the terms multiplied by $\delta_{im}$ and $\delta_{j(m-1)}$ are among the components whose evolution contains no active bracket, by the symmetry wall equations above. In the next identity the two frame remainders come from the equations for $\ve_i$ and $\ve_{m-1}$, respectively. We obtain
\be
\aligned
 \del_t\ve_i^{\loc} &=\term^{\neq m}_1-\delta_{im}(d_m\ve_{m-1}+ \widetilde\vb_m \term^{\neq m}_1),\\
 \del_t(\vS_i{}^j)^{\loc}
 &=\term^{\neq m}_2-d_m(\delta_{im} \vS_{m-1}{}^j-\delta_{j(m-1)} \vS_i{}^m)
 -\widetilde\vb_m(\delta_{im} \del_t\vS_{m-1}{}^j-\delta_{j(m-1)} \del_t\vS_i{}^m).
\endaligned
\ee
The desired estimate follows from \autoref{lem:local-wall-primitive} and the rolling bounds.
\ese
On the other hand, for the torsion, differentiating in~$t$ the commutator defining the localized torsion gives the expected identity. In the single-wall equations, the time derivatives of the localized shear and frame vanish, so the localized torsion is also constant.
\end{proof}

\subsection{Approximation by single-wall solutions}

\paragraph{The frozen solution.}

The entrance time is fixed by the trajectory at $x_*$ and is common to the entire slice. Spatial differentiation of the frozen fields therefore differentiates the entrance data but never a switching time. At each spatial point we freeze $C_A$ at entry. The explicit single-wall solution of~\autoref{lem:single-wall-sol} then gives a comparison up to any time in the bounce. At $x_*$ we distinguish the change of velocity at a completed passage from the estimates available before exit.

\begin{definition}\label{def:frozen-single-wall}
Under the assumptions of~\autoref{prop:rolling-wall-coefficient}, one defines the \niceword{frozen single-wall solution} by~\eqref{va-vb-single-wall} with $C_A^{\rm fro}(x)=C_A(t_{2q+1},x)$ and the same entrance values of $\va,\vb$ as the Einstein solution. In terms of~\eqref{PA-RA-expr} and~\eqref{eq:local-normal-speed-amplitude}, the parameters, evaluated with the true entrance values of $\mu$ and $X$, are
\be
\aligned
 \vb_\diamond(x)&=P_A\vb(t_{2q+1},x),& \va_\diamond(x)&=P_A\va(t_{2q+1},x)-t_{2q+1}\vb_\diamond(x),\\
 \mu_\diamond(x)&=\mu(t_{2q+1},x),& t_\diamond(x)&=t_{2q+1}-X(t_{2q+1},x)/\mu_\diamond(x).
\endaligned
\ee
The frozen lapse is $\vL_{\rm fro}=e^{-\sum_i\va_{\rm fro}^i}$.
The frozen frame, shear and torsion are determined by the change in normal velocity divided by the signed entrance coefficient
\be
\widetilde\vb_A^{\rm diff}(t,x) \coloneqq \bigl(w_A\cdot\vb_{\rm fro}(t,x) - w_A\cdot\vb(t_{2q+1},x)\bigr)/(2C_A^{\rm fro}) .
\ee
\bei
\item In the case $A=1$ of a gravitational wall, one has
\be
\aligned
\ve^{\rm fro}_i(t,x) & = \ve_i(t_{2q+1},x),
\\
\vT_{\rm fro}{}^i{}_{jk}(t,x) & = \vT^i{}_{jk}(t_{2q+1},x),
\\
\vS^{\rm fro}{}_i{}^j(t,x) & = \vS_i{}^j(t_{2q+1},x) - \Bigl( \mathcal T^{\rm fro}{}_i{}^j \, \widetilde\vb_1^{\rm diff}+\mathcal D^{\rm fro}{}_i{}^j(\widetilde\vb_1^{\rm diff}) \Bigr)(t,x) ,\qquad i<j,
\endaligned
\ee
where $\mathcal T^{\rm fro}{}_i{}^j$ and $\mathcal D^{\rm fro}{}_i{}^j$ are given by~\eqref{Tij-Dij} with the entrance torsion and frame.

\item For a symmetry wall $A=m$, $2\leq m\leq n$, one has
\be
\aligned
\ve_i^{\rm fro}(t,x) & = \ve_i(t_{2q+1},x), \qquad i\neq m,
\\
\ve_m^{\rm fro}(t,x) & = \ve_m(t_{2q+1},x) + \widetilde\vb_m^{\rm diff}(t,x) \,\ve_{m-1}(t_{2q+1},x),
\\
\vS^{\rm fro}{}_i{}^j(t,x) & = \vS_i{}^j(t_{2q+1},x) + \widetilde\vb_m^{\rm diff}(t,x) \,(\delta_{im} \vS_{m-1}{}^j-\delta_{j(m-1)} \vS_i{}^m)(t_{2q+1},x),\enspace i<j.
\endaligned
\ee
The frozen torsion scalars are defined by
\be
[\ve_i^{\rm fro},\ve_j^{\rm fro}]= \sum_k\vT_{\rm fro}{}^k{}_{ij} \ve_k^{\rm fro}.
\ee
\eei
\end{definition}
In both cases the active scalar $2C_A^{\rm fro}$ keeps its entrance value. By~\eqref{va-vb-single-wall} and $G(w_A,w_A)=2$, we have
\be
 \del_t\widetilde\vb_A^{\rm diff}=2C_A^{\rm fro}e^{-2w_A\cdot\va_{\rm fro}},\qquad
 \widetilde\vb_A^{\rm diff}(t_{2q+1},x)=0 .
\ee
For $A=1$, the frozen frame and torsion are constant in time, so $\mathcal D^{\rm fro}{}_i{}^j$ commutes with $\del_t$. Differentiating the frozen shear therefore gives both terms in the gravitational shear equation.
For $A=m\geq2$, the factors multiplying $\widetilde\vb_m^{\rm diff}$ are constant. Differentiating the bracket of the frozen frame vectors gives the torsion equation, including the spatial derivatives of the coefficient. Thus all single-wall evolution equations hold. Writing $W_A^{\rm fro}=e^{-2w_A\cdot\va_{\rm fro}}$, we also have
\be
 G(\vb_{\rm fro},\vb_{\rm fro})+2(C_A^{\rm fro})^2W_A^{\rm fro}
 =-\Big(2\sum_{B\ne A}C_B^2W_B+\term^2_2\Big)(t_{2q+1},x).
\ee
Indeed, the two time derivatives on the left cancel, and~\eqref{Hdom} gives the entrance value. The frozen flow therefore preserves a possibly nonzero Hamiltonian defect. We impose no momentum constraint on this comparison flow.

\begin{proposition}[Comparison with the frozen solution during a single bounce]\label{prop:rolling-bounce-comparison}
Under the assumptions of~\autoref{prop:rolling-wall-coefficient}, consider the frozen solution of~\autoref{def:frozen-single-wall}. At any time $t$ reached during the bounce, the following estimates hold at each $x\in\Mcal_t$, with all integrals taken along the line of fixed $x$.
\bei

\item \emph{Metric exponents, velocity and lapse.} One writes the velocity equation with its signed remainder on the right and sets
\be
 \del_t\vb=2C_A^2W_Aw_A+\term^{\neq A}_2,\qquad
 \epsilon_A=|\term^{\neq A}_2|+\mu\,\big|\del_t\log|C_A|\big|.
\ee
From the entrance up to any time reached during the bounce one has
\be
\aligned
 |\va(t)-\va_{\rm fro}(t)| &\lesssim_n\int_{t_{2q+1}}^t(t-u)\epsilon_A(u)\,du,\\
 |\vb(t)-\vb_{\rm fro}(t)| &\lesssim_n\int_{t_{2q+1}}^t\big(1+(t-u)\mu(u)\big)\epsilon_A(u)\,du .
\endaligned
\ee
Here $\mu$ is evaluated on the true trajectory as in~\autoref{def:local-trajectories}. In particular, one has
\be
 |\log(\vL/\vL_{\rm fro})|\lesssim_n |\va-\va_{\rm fro}|,\qquad
 |C_A-C_A^{\rm fro}|(t,x)\lesssim_n\int_{t_{2q+1}}^te^{-2\hsub(u)}\Phi_2(u) \, du.
\ee

\item \emph{Frame.} For a symmetry wall $A=m$ the only varying frozen vector is
\be
 \ve_m^{\rm fro}(t)=\ve_m(t_{2q+1})+
 \frac{\mu_\diamond}{2C_m^{\rm fro}}\bigl(\tanh(\mu_\diamond(t-t_\diamond))-\tanh X(t_{2q+1})\bigr)\ve_{m-1}(t_{2q+1}).
\ee
For a gravitational bounce all frozen vectors are constant. With $J_A=2C_AW_A$ and $J_A^{\rm fro}=2C_A^{\rm fro}W_A^{\rm fro}$, one has
\be
\aligned
 |\ve_i(t)-\ve_i^{\rm fro}(t)|_{g_{\ehat}}
 &\lesssim_n\Big(1+\frac{\mu_\diamond}{|C_A^{\rm fro}|}\Big)
 \int_{t_{2q+1}}^t\Xi_{\ve}e^{-2\hsub}\Phi_1\,du
 +\int_{t_{2q+1}}^t\Xi_{\ve}|J_A-J_A^{\rm fro}|\,du .
\endaligned
\ee
Except for $\ve_m$ on a symmetry bounce at wall $m$, one may omit both $\mu_\diamond/|C_A^{\rm fro}|$ and the second integral.

\item \emph{Shear and torsion.} One sets
\be
\aligned
 \epsilon_{A,0} & \coloneqq e^{-2\hsub}\Phi_2
 +(1+ \Xi_{\vS})|J_A-J_A^{\rm fro}|,\\
 \epsilon_{A,1} & \coloneqq\max_i
|\ve_i(J_A)-\ve_i^{\rm fro}(J_A^{\rm fro})|.
\endaligned
\ee
Then one obtains
\be
\aligned
 & \max_{i<j}|\vS_i{}^j-\vS^{\rm fro}{}_i{}^j|
 + \max_{i,j,k}|\vT^k{}_{ij}-\vT_{\rm fro}{}^k{}_{ij}|\\
 & \qquad\lesssim_n \big(1+\mu_\diamond/|C_A^{\rm fro}|\big)^2
\int_{t_{2q+1}}^t\epsilon_{A,0}(u,x)\,du+\int_{t_{2q+1}}^t\epsilon_{A,1}(u,x)\,du.
\endaligned
\ee
For the shear alone in a symmetry bounce, one may omit $\epsilon_{A,1}$ and replace the square by the first power. For a gravitational bounce the first power suffices for the shear, and one has
\be
\max_{i,j,k}|\vT^k{}_{ij}-\vT_{\rm fro}{}^k{}_{ij}|\lesssim_n
 \int_{t_{2q+1}}^te^{-2\hsub(u)}\Phi_2(u) \, du.
\ee
\eei
\end{proposition}\par

By~\autoref{prop:rolling-wall-coefficient} and the sharper estimate~\eqref{equa-err-fc} for $\del_t C_A$ and the velocity remainder, $\epsilon_A\lesssim_n(1+\mu e^{\hstop})e^{-2\hsub}\Phi_2$. Since $w_A\cdot\va\geq0$, the mean value theorem gives
\be
 |J_A-J_A^{\rm fro}|\leq 2|C_A-C_A^{\rm fro}|
 +4|C_A^{\rm fro}|\,|w_A\cdot(\va-\va_{\rm fro})|
     \max(1,W_A^{\rm fro}).
\ee
Here the frozen height may be negative. The explicit profile gives $W_A^{\rm fro}\leq\mu_\diamond^2/(4|C_A^{\rm fro}|^2)$. In $\epsilon_{A,1}$ the derivatives also act on the entrance data. We keep this integral separate for the differentiated estimates of~\autoref{part:2}.

\begin{proof}
\noindent{\bf 1.} \emph{Metric exponents, velocity and frame.}
By the causal past property of~\autoref{def:rolling-region}, the fixed spatial line through $(t,x)$ stays in the development back to the entrance. We include $C_A$ in the state of the single-wall flow, with frozen equation $\del_t C_A=0$. At an intermediate time fix the height $z=w_A\cdot\va$, normal velocity $v=w_A\cdot\vb$ and $\lambda=\log|C_A|$. By~\eqref{va-vb-single-wall} and~\eqref{mu-tau-params} the height and velocity after a time $d\geq0$ are
\bse
\be
 z_d=z+\log\cosh(X+\mu d)-\log\cosh X,\qquad
 v_d=\mu\tanh(X+\mu d).
\ee
Here $\mu,X$ are evaluated at the starting point. At fixed $z$ we have
\be
 \partial_v\mu=v/\mu,\quad \partial_v X=1/\mu,\qquad
 \partial_\lambda\mu=\mu(1-v^2/\mu^2),\quad \partial_\lambda X=-v/\mu .
\ee
 In differentiating $z_d$ we use $|\tanh(X+\mu d)-\tanh X|\leq\mu d$. For $v_d$ the prefactor $\mu$ cancels the inverse power in $\partial_v X$. Thus the following bounds hold even at the turn $v=0$
\be
 \max\big(|\partial_v z_d|,\mu^{-1}|\partial_\lambda z_d|\big)\leq2d,\qquad
 \max\big(|\partial_v v_d|,\mu^{-1}|\partial_\lambda v_d|\big)\leq2+\mu d .
\ee
\ese
The tangential motion is free. Let $\mathcal F_d$ denote the frozen flow in the variables $(\va,\vb,\lambda)$. Along the true solution $y(u)=(\va,\vb,\log|C_A|)(u,x)$ the chain rule gives
\bse
\be
 \frac{d}{du}\mathcal F_{t-u}(y(u))
 =D\mathcal F_{t-u}(y(u))\big(0,\term^{\neq A}_2,\del_u\log|C_A|\big).
\ee
Indeed the derivative with respect to the duration cancels the frozen vector field. The composition equals the solution frozen at entrance at the lower endpoint and $y(t)$ at the upper endpoint. Only the derivatives with respect to $\vb$ and $\lambda$ occur, since $\del_u\va=\vb$ exactly. We integrate the two differential bounds, using~\eqref{PA-RA-expr} to recombine the normal and tangential components. This proves both estimates without dividing by the velocity at the turn. The lapse estimate follows from the gauge condition, and the estimate for the wall coefficient from~\autoref{prop:rolling-wall-coefficient}. For $A=m$ we integrate. For the frame we use the frozen symmetry equation and the expression for the potential at any wall
\be
\del_t\ve_m^{\rm fro}=J_m^{\rm fro}\ve_{m-1}^{\rm fro},
 \qquad W_A^{\rm fro}= \frac{\mu_\diamond^2}{4(C_A^{\rm fro})^2} \cosh^{-2}(\mu_\diamond(t- t_\diamond)).
\ee
All terms discarded from~\eqref{Edom} are bounded in $g_{\ehat}$ by $C_n\Xi_{\ve}e^{-2\hsub}\Phi_1$. This proves the estimate for every vector except $\ve_m$ on a symmetry bounce. For that vector we write
\be
 J_m\ve_{m-1}-J_m^{\rm fro}\ve_{m-1}^{\rm fro}
 =(J_m-J_m^{\rm fro})\ve_{m-1}+J_m^{\rm fro}(\ve_{m-1}-\ve_{m-1}^{\rm fro}).
\ee
\ese
We use the bound just proved for $\ve_{m-1}$ and $\int_{t_{2q+1}}^t|J_m^{\rm fro}|\,du\leq\mu_\diamond/|C_m^{\rm fro}|$ from the frozen profile.

\bse
\vskip.2cm
\noindent{\bf 2.} \emph{Shear and torsion.}
For a gravitational bounce, the frozen torsion is constant and every bracket in the dominant torsion equation~\eqref{Tdom} belongs to a symmetry wall. Integrating gives the last bound. Subtracting the shear equations, we use
\be
 J_1\mathcal T_i{}^j-J_1^{\rm fro}\mathcal T^{\rm fro}{}_i{}^j=J_1^{\rm fro}(\mathcal T_i{}^j-\mathcal T^{\rm fro}{}_i{}^j)+(J_1-J_1^{\rm fro})\mathcal T_i{}^j.
\ee
The differentiated term is bounded by $C_n\epsilon_{A,1}$ and enters only the shear. Integrating once for the torsion and then for the shear thus gives a single factor $\mu_\diamond/|C_A^{\rm fro}|$ on the torsion contribution.

For a symmetry wall $A=m$, the algebraic part of the torsion equation acts on a tensor $T$ antisymmetric in its lower indices through
\be
 (LT)^k{}_{ij}=-\delta_{im}T^k{}_{j(m-1)}+\delta_{jm}T^k{}_{i(m-1)}-\delta_{k(m-1)}T^m{}_{ij}.
\ee
We split the difference as $J_m^{\rm fro}L(\vT-\vT_{\rm fro})+(J_m-J_m^{\rm fro})L\vT$. The latter term and the discarded terms are bounded by $C_n\epsilon_{A,0}$. With $D_i=\ve_i(J_m)-\ve_i^{\rm fro}(J_m^{\rm fro})$, the differentiated source is
\be
 H^k{}_{ij}=\delta_{k(m-1)}(\delta_{jm}D_i-\delta_{im}D_j),\qquad LH=0 .
\ee
Indeed, $H^m{}_{ij}=0$ and the two terms acting on the lower indices are opposite multiples of $\delta_{im}\delta_{jm}D_{m-1}$. The lower and upper index actions commute. The upper action squares to zero, and applying the lower action twice gives a multiple of $T^k{}_{(m-1)(m-1)}=0$. Thus $L^3=0$ by the binomial formula. In particular $LH(u)=0$ for every source time $u$, even though the components $D_i$ vary. The propagator $\exp(L\int_u^t J_m^{\rm fro})$ is quadratic and acts as the identity on $H$. For shear the action $S_i{}^j\mapsto\delta_{im}S_{m-1}{}^j-\delta_{j(m-1)}S_i{}^m$ squares to zero for $i<j$, and there is no differentiated source. The entrance differences vanish, so variation of constants gives the stated estimates since~\eqref{va-vb-single-wall} yields
\be
 \int_{t_{2q+1}}^t|2C_A^{\rm fro}W_A^{\rm fro}|\,du\leq \frac{\mu_\diamond}{|C_A^{\rm fro}|}. \qedhere
\ee
\ese
\end{proof}\par

\paragraph{Reflection of the velocity and duration of a bounce.}

We now work at $x_*$. Write $t_i=t_{2q+1}$ for entry, $t_e=t_{2q+2}$ for the exit if the solution reaches it, $z=w_A\cdot\va$ and $u=w_A\cdot\vb$. We use $\mu$ from~\eqref{eq:local-normal-speed-amplitude} and $\mu_\diamond=\mu(t_i)$. For a completed bounce only, in the comparison of switching times in~\autoref{prop:solid-return-times} below we retain the weighted error
\bel{eq:accumulated-bounce-defect}
 D_A\coloneqq\int_{t_i}^{t_e}(1+\mu_\diamond e^{\hstop(s)})e^{-2\hsub(s)}\Phi_2(s)\,ds .
\ee
For the velocity and the duration we can omit the factor $1+\mu_\diamond e^{\hstop}$. We estimate these quantities up to the observation time, reserving the reflection law for a completed passage.

\begin{proposition}[Velocity during a bounce and reflection at exit]\label{prop:rolling-impulse}
Under the assumptions of~\autoref{prop:rolling-wall-coefficient}, let $t$ be any time reached during a bounce against wall $A$, including the exit if the solution has been continued that far.

\bei

\item \emph{Velocity.} At each such time $t$ one has
\bel{eq:bounce-speed-variation}
 |\mu(t)-\mu_\diamond|+|P_A\vb(t)-\vb_\diamond|
 \lesssim_n\int_{t_i}^te^{-2\hsub(s)}\Phi_2(s)\,ds .
\ee
If the exit is reached, one has
\bel{eq:exit-velocity-map}
 \bigl|\vb(t_e)-\vb(t_i)-(-u(t_i))_+w_A\bigr|
 \lesssim_n\int_{t_i}^{t_e}e^{-2\hsub(s)}\Phi_2(s)\,ds
 +\sum_{s\in\{t_i,t_e\}}|C_A(s)|e^{-z(s)} .
\ee
Here $v_+=\max(v,0)$. The leading outgoing velocity is $R_A\vb(t_i)$ for $u(t_i)<0$ and $\vb(t_i)$ for $u(t_i)\geq0$.

\item \emph{Duration.} If $\int_{t_i}^te^{-2\hsub(s)}\Phi_2(s)\,ds\leq c_n\mu_\diamond$ with $c_n$ sufficiently small, then
\bel{eq:observed-bounce-duration}
 t-t_i\lesssim_n\frac{\hsub(t)}{\mu_\diamond},\qquad
 t_e-t_i\geq\frac{\hsub(t_e)}{6\mu_\diamond}\quad\text{if }t=t_e .
\ee
\eei
\end{proposition}
The reflection estimate uses both endpoints. The velocity estimate applies up to every time reached during the bounce.

At the respective threshold crossings we obtain from~\autoref{def:billiard-decomposition}
\be
 u(t_i)\leq\frac{\del_t\hsub(t_i)}{3}\quad\text{after a Kasner epoch},\qquad
 u(t_e)\geq\frac{2\del_t\hsub(t_e)}{3}\geq0 .
\ee
Since the entrance level moves, even an initial Kasner epoch does not by itself guarantee $u(t_i)<0$. At an actual crossing, $|C_A|\leq\Xi_{\vS}/2$ and~\eqref{equa-Phione} give
\be
 |C_A|e^{-z}\leq\frac12\Phi_1 e^{-2\hstop}
 \begin{cases}
 e^{-\hsub/12}&\text{at entry},\\
 e^{-5\hsub/12}&\text{at exit}.
 \end{cases}
\ee
If the first bounce starts below its entrance level we keep the actual initial term in~\eqref{eq:exit-velocity-map}.

\begin{proof}
\bse
\noindent{\bf 1.} \emph{Normal and tangential velocities.}
By~\eqref{delt-mu-X}, \eqref{equa-err-fc}, $|u|\leq\mu$ and $4|C_A|W_A/\mu\leq2$, we have
\be
 |\del_t\mu|+|\del_t(P_A\vb)|\lesssim_ne^{-2\hsub}\Phi_2,
\ee
since $P_Aw_A=0$. Integration yields~\eqref{eq:bounce-speed-variation}. At exit the first crossing of the upper level gives $u(t_e)\geq0$ and we use $0\leq\mu-|u|\leq2|C_A|e^{-z}$. In particular, without a sign assumption at entry, we obtain
\be
 \big|u(t_e)-|u(t_i)|\big|
 \leq |\mu(t_e)-\mu_\diamond|+2\sum_{s\in\{t_i,t_e\}}|C_A(s)|e^{-z(s)}.
\ee
Recombining the two components by~\eqref{PA-RA-expr} gives~\eqref{eq:exit-velocity-map}, since $|u(t_i)|-u(t_i)=2(-u(t_i))_+$.
\ese

\bse
\vskip.2cm
\noindent{\bf 2.} \emph{Duration up to the observation time.}
On $I=[t_i,t]$, smallness of the integral in~\eqref{eq:bounce-speed-variation} and the switching levels give
\be
 \mu_\diamond/2\leq\mu\leq2\mu_\diamond,\qquad
 |u|\leq2\mu_\diamond,\qquad 0\leq z\leq2\hsub(t)/3.
\ee
If the exit is reached, we therefore obtain
\be
 \hsub(t_e)/3\leq z(t_e)-z(t_i)=\int_{t_i}^{t_e}u(s)\,ds
 \leq 2\mu_\diamond(t_e-t_i),
\ee
even if the first bounce starts below its entrance level.
\ese
\bse
For the upper bound we use $\del_t u=4C_A^2W_A+\mathfrak r$, where $\mathfrak r=w_A\cdot\term^{\neq A}_2$ satisfies $\int_I|\mathfrak r|\,ds\lesssim_n\mu_\diamond$. Integrating and then using $\del_t z=u$, we obtain
\be
 \int_I4C_A^2W_A\,ds\leq u(t)-u(t_i)+\int_I|\mathfrak r|\,ds\lesssim_n\mu_\diamond ,
\ee
\be
 \int_I u^2\,ds=(zu)(t)-(zu)(t_i)-\int_I z\,\del_s u\,ds
 \lesssim_n\hsub(t)\mu_\diamond .
\ee
Indeed $-4zC_A^2W_A\leq0$. Since $\hsub\geq1$, the two bounds give
\be
\tfrac14\mu_\diamond^2(t-t_i)\leq\int_I(u^2+4C_A^2W_A)\,ds
\lesssim_n\mu_\diamond\hsub(t).\qedhere
\ee
\ese
\end{proof}

\paragraph{Estimates from the entrance data.}
Under the same smallness condition through the observation time $t$, if $\hsub(v)\leq H(1+v)^\eta$ for $H>0$ and $0<\eta<1$, the upper bound in~\eqref{eq:observed-bounce-duration} gives
\be
 t-t_i\lesssim_{n,\eta}
 \frac{H(1+t_i)^\eta}{\mu_\diamond}
 +\Bigl(\frac H{\mu_\diamond}\Bigr)^{1/(1-\eta)}.
\ee
Indeed, if $t-t_i\leq1+t_i$ then $1+t\leq2(1+t_i)$. Otherwise $1+t=1+t_i+(t-t_i)<2(t-t_i)$, so $(t-t_i)^{1-\eta}\lesssim_n H/\mu_\diamond$.

A decrease in height during the bounce gives a signed bound even on a return to the same wall. Indeed, for $t>t_i$ the inequality $\del_t u\geq-|\mathfrak r|$ gives
\bse
\be
 -u(t_i)\geq\frac{z(t_i)-z(t)}{t-t_i}-\int_{t_i}^{t}|\mathfrak r(s)|\,ds .
\ee
Here $\mathfrak r=w_A\cdot\term^{\neq A}_2$ as in the proof above. When the height first decreases from $\hsub(t_i)/3$ to $\hsub(t_i)/6$ in~\autoref{prop:drop-signed-scalar} below, the numerator is $\hsub(t_i)/6$. If the exit is reached, even on a direct passage, we have
\be
 |u(t_i)|\geq\frac{\hsub(t_e)}{3(t_e-t_i)}
 -2|C_A(t_i)|e^{-z(t_i)}
 -\int_{t_i}^{t_e}\bigl(|\mathfrak r|+2e^{-z}|\del_s C_A|\bigr)\,ds .
\ee
\ese
Indeed, the average of $u$ is at least the first term, while $u\leq\mu$ and $|\del_t\mu|\leq|\mathfrak r|+2e^{-z}|\del_tC_A|$ by~\eqref{delt-mu-X}. We give the corresponding estimate on the whole ball in~\autoref{prop:linear-depth} below. We use the preceding free flight in~\autoref{prop:moving-entrance} below.

\section{Squeezing estimates of the cosmological billiard}
\label{sec:squeezing}

\subsection{Basic pointwise bounds}

\paragraph{Comparison with the dominant billiard.}
On a pointed rolling development, we extend the squeezing estimates of~\autoref{thm:dominant-billiard-squeezing} to the cosmological billiard. We compare the spatial error terms with the dominant potential, recover causality and integrate the velocity equation. The resulting bounds on compression and hyperboloidal time control the number and duration of the passages, including the last passage when observation ends before exit. We study the construction and stability of these developments in~\autoref{part:2}. A \emph{normal flow line} is an integral curve of the future unit normal to the slices, parametrized by the coordinate time as $t\mapsto(t,x)$ with $x$ fixed. The estimates hold on every segment of such a line within the development. Asymptotic statements concern lines present for all future times.

\paragraph{Preservation of causality.}
Recall $W_A=e^{-2w_A\cdot\va}$ and $\Ucal_{\dom}=\sum_A C_A^2W_A$. The nonnegative wall-height condition of~\autoref{def:pointwise-rolling-regime} gives $W_A\leq1$. To check this condition by continuation, we also give the preliminary estimates with only the sign condition omitted. The \niceword{relative error factor at order two} is defined in terms of~\eqref{equa-Phitwo} by
\bel{eq:relative-wall-factor}
\Phi_{2,\mathrm{rel}}(t)\coloneqq C_n(1+2n^2)^2\Phi_2(t)e^{2\hstop(t)-3\hsub(t)/2},
\ee
where $C_n$ is the dimensional constant in~\eqref{eq:relative-wall-remainders}. The change of frame is already included in $\Phi_2$ through~\eqref{equa-Phione}.

\Needspace{4\baselineskip}
\begin{proposition}[Causality of the billiard trajectory]\label{prop:basic-bounds-timelike}
Assume the rolling conditions at order $2$, $\sup_t\Phi_{2,\mathrm{rel}}(t)<1$, and future timelikeness of $\va(t_0,x)$ and $\vb(t_0,x)$ at every initial point. For the sign of the heights it suffices to impose the weaker initial bound $W_A(t_0,x)<2n^2e^{2\hstop(t_0)}$ for every $A,x$. Then $\va$ and $\vb$ remain future timelike and one has
\be
\aligned
 \max_i|\vb^i|& \leq \vbtot, \qquad
 \max_i|\va^i(t,x) - \va^i(t_0,x)|\leq \vatot(t,x) - \vatot(t_0,x),\\
 \Ucal_{\dom} &<-G(\vb,\vb)\leq (\del_t\rho)^2, \qquad
 \rho\coloneqq(-G(\va,\va))^{1/2}, \qquad \del_t\rho>0.
\endaligned
\ee
\end{proposition}
The sign depends on the relative error. A bound on the absolute error alone would not give it.
\phantomsection\label{rates:use:5406}

\paragraph{Bounds on subdominant terms.}

The pointwise nondegeneracy of the wall coefficients in~\autoref{def:pointwise-rolling-regime} is important here, even though some inactive coefficients may vanish.

\Needspace{4\baselineskip}
\begin{lemma}[Relative bounds on subdominant terms]\label{lem:squeezing-acceptable}
Under the order-two rolling conditions, even without the nonnegative wall-height condition, for every dominant wall $A$ one has the \niceword{pointwise comparison with the dominant potential}
\bel{eq:wall-potential-comparison}
 W_A(t,x)\leq e^{2 \hstop(t)}\Ucal_{\dom}(t,x)
\ee
and the \niceword{relative error estimate for the dominant potential}
\bel{eq:relative-wall-remainders}
\aligned
 &\max\Big( |G(\vb,\vb)+2 \Ucal_{\dom}|,\ \Big|\del_t\vb-2 \sum_A C_A^2 W_Aw_A\Big|\Big)\\
 & \leq C_n\Phi_{2,0}(t)\max(1,\max_B W_B(t,x))^2e^{2 \hstop(t)-2 \hsub(t)}\Ucal_{\dom}(t,x).
\endaligned
\ee
Under the full rolling conditions the squared maximum on the right is one. Even under the weaker bound $W_B\leq 2n^2 e^{2\hstop}$ for every $B$, both errors are bounded by $\Phi_{2,\mathrm{rel}}\Ucal_{\dom}$.
\end{lemma}
\phantomsection\label{rates:use:5431}
\begin{proof}
For this calculation alone, we write $M=\max_A W_A(t,x)$ at the given point $(t,x)$. If all coefficients have the prescribed lower bound, the first inequality follows immediately. Otherwise, for the wall $A$ with $w_A\cdot\va\leq \fsub(\vatot)$, the ridge inequality~\eqref{eq:fundamental-rolling-pointwise} gives $w_B\cdot\va\geq2 \fsub(\vatot)-w_A\cdot\va\geq w_A\cdot\va$ for all $B\neq A$. Thus $M=W_A(t,x)$, and $C_A^2 \geq e^{-2 \hstop}$ yields the same inequality.

At most one dominant bracket exceeds $e^{-2 \hsub}$. By the factorization in~\autoref{lem:subdom-brack}, every subdominant bracket contains at least two distinct dominant factors, each to a power at most three. We keep two distinct factors, one bounded by $M$ and the other by $e^{-2 \hsub}$, choosing the former to be the exceptional factor if present. All remaining factors are bounded by one, apart from at most two further powers of the exceptional factor. Consequently, the subdominant bracket is bounded by $M\max(1,M)^2e^{-2 \hsub}$. The Hamiltonian constraint and the velocity equation in~\autoref{sec:equations} express the two remainders as sums of such brackets times monomials of differential order at most two. The rolling bounds at order two~\eqref{equa-allbounds} and the change of frame in~\autoref{subsec:truncated-pointwise-gevrey} bound each monomial by $C_n\Phi_{2,0}$. Using $M\leq e^{2 \hstop}\Ucal_{\dom}$ proves the desired estimate. Under the additional wall bound, $\max(1,M)^2 \leq(1+2n^2)^2e^{4\hstop}$, since $\hstop\geq0$.
\end{proof}

\paragraph{Persistence of the wall bounds.}

For admissible rolling parameters, multiplying~\eqref{eq:relative-wall-factor} by $t^6$ gives
\be
 t^6\Phi_{2,\mathrm{rel}}(t)
 \lesssim_n\Phi_2(t)e^{-4\hstop(t)}
 \exp\bigl(-\tfrac32(\hsub(t)-4\hstop(t)-4\log t)\bigr)\longrightarrow0
\ee
by~\eqref{hsub-is-big} and~\eqref{eq:rolling-parameter-bounds}. This gives decay at late times even when $\Phi_2$ itself does not decay. The uniform smallness required in~\autoref{prop:basic-bounds-timelike} must still be checked on the initial interval.

\begin{lemma}[Persistence of the upper bound on the wall brackets]\label{lem:persistent-wall-bound}
Assume the order-two rolling conditions except for the nonnegative wall-height condition, $\sup_t\Phi_{2,\mathrm{rel}}(t)<1$, and $W_A(t_0,x)<2n^2e^{2\hstop(t_0)}$ for every $A,x$. Throughout the development, one has the \niceword{persistent wall bound}
\bel{eq:rolling-wall-bound}
 W_A(t,x)<2n^2 e^{2 \hstop(t)},\qquad A\in\Acal.
\ee
In particular, both relative error bounds of~\autoref{lem:squeezing-acceptable} hold with the factor $\Phi_{2,\mathrm{rel}}(t)$.
\end{lemma}
\begin{proof}
At the first equality on a normal flow line, all the wall brackets satisfy the non-strict bound, so the constraint estimate implies $\Ucal_{\dom}\leq-G(\vb,\vb)\leq n^2 \deltab^2$. The pointwise comparison~\eqref{eq:wall-potential-comparison}, applied to the wall attaining equality, gives $\Ucal_{\dom}\geq 2n^2$. This contradicts $\deltab<1$.
\end{proof}

\paragraph{A criterion for positive wall heights.}
Under~\autoref{lem:persistent-wall-bound}, the comparison~\eqref{eq:wall-potential-comparison} and the constraint give
\bel{eq:wall-height-sufficient}
 W_A\leq e^{2\hstop}\Ucal_{\dom}<e^{2\hstop}\vbtot^2,\qquad A\in\Acal.
\ee
Thus $e^{\hstop}|\vbtot|\leq1$ suffices for strict positivity. Under~\autoref{prop:basic-bounds-timelike}, one may instead use $e^{\hstop}\del_t\rho\leq1$, since $\Ucal_{\dom}<(\del_t\rho)^2$. In particular, starting with positive heights, one can apply the estimates up to a first zero by continuity and exclude it by either test. The weaker bound~\eqref{eq:rolling-wall-bound} alone would allow $W_A>1$.

\begin{proof}[Proof of~\autoref{prop:basic-bounds-timelike}]
By~\autoref{lem:persistent-wall-bound} and~\autoref{lem:squeezing-acceptable}, $-G(\vb,\vb)\geq (2-\Phi_{2,\mathrm{rel}})\Ucal_{\dom}>\Ucal_{\dom}>0$.
The time orientation persists by continuity, and $\del_t\va=\vb$ implies the assertions on $\va$ by integration along the normal flow lines. The component bounds follow from~\autoref{lem:fut-u} below. The reverse Cauchy--Schwarz inequality gives
$\del_t\rho=-G(\va,\vb)/\rho\geq\sqrt{-G(\vb,\vb)}$.
\end{proof}

\subsection{Evolution of the metric velocity}
\label{section-212}

\paragraph{Integrability of the dominant potential.}

We recover the time integrability of the dominant potential and control the total variation of the metric velocity. Recall from~\autoref{prop:part-cone} that $V_{\mathrm{tot}}=\sum_i V^i>0$ for every vector $V$ in the restricted chamber $\Chamberred(w)$.

\Needspace{4\baselineskip}
\begin{proposition}[Integrated bounds on the dominant potential and the change in velocity]\label{prop:basic-bounds-integrable}
Under the assumptions of~\autoref{prop:basic-bounds-timelike}, suppose that $\sup_t\Phi_{2,\mathrm{rel}}(t)$ is sufficiently small, depending only on $n$. Then for every $V\in\Chamberred(w)$, along every normal flow line present on $[\underline t,\overline t]$, one has the \niceword{integrated squeezing estimate}
\bel{intUdomplus}
 \int_{\underline t}^{\overline t} \Ucal_{\dom}(t,x) \,dt
 \lesssim_n \frac{G(-V,\vb(\underline t,x))-G(-V,\vb(\overline t,x))}{V_{\mathrm{tot}}}
 \lesssim_n\vbtot(\underline t,x)
\ee
and one also has
\be
 |\vb(\overline t,x) - \vb(\underline t,x)|\lesssim_n\int_{\underline t}^{\overline t} \Ucal_{\dom}(t,x) \,dt .
\ee
\end{proposition}

\paragraph{Upper and lower bounds on the velocity.}

We next quantify the decay of the positive component $G(-V,\vb)$ and deduce a lower bound on the growth of the volume exponent.

\begin{proposition}[Velocity and compression estimates]\label{prop:basic-bounds-lower-velocity-rolling}
Under the assumptions of~\autoref{prop:basic-bounds-integrable}, for any $V\in\Chamberred(w)$ with $V_{\mathrm{tot}}=1$, one has along each normal flow line
\bel{eq:rolling-velocity-comparison}
 G(-V,\vb(t)) \geq\frac{G(-V,\vb(t_0))}{1+C_n(t-t_0)G(-V,\vb(t_0))},\qquad G(-V,\vb(t)) \leq \frac{G(-V,\va(t) - \va(t_0))}{t-t_0}, \qquad t>t_0.
\ee
For $t\geq t_0$ on the same line one also has the \niceword{upper bounds on velocity and compression}
\bel{eq:explicit-velocity-compression}
 \vbtot(t)\leq\frac32\vbtot(t_0),\qquad
 \vatot(t)\leq\vatot(t_0)+\frac32(t-t_0)\vbtot(t_0).
\ee
In particular, along each such flow line, $\vbtot\gtrsim t^{-1}$ and $\vatot\gtrsim\log t$ for all sufficiently late times.
\end{proposition}

\paragraph{Monotonicity of the velocity components.}

The proofs of the preceding two propositions rely on the same monotonicity estimate for $G(-V,\vb)$.

\begin{lemma}[Differential bounds on the velocity paired with a timelike vector]\label{lem:basic-bounds-nb}

Consider a pointed development satisfying the rolling conditions at order $2$ with the nonnegative wall-height condition relaxed to the persistent wall bound~\eqref{eq:rolling-wall-bound}. Fix $V\in\Chamberred(w)$ and assume that $\sup_t\Phi_{2,\mathrm{rel}}(t)$ is sufficiently small, depending only on $n$. Then one has the \niceword{differential squeezing estimate}
\bel{bound-NGVb-corr}
 c_n V_{\mathrm{tot}} \Ucal_{\dom}
 \leq - \del_t(G(-V,\vb))
 \leq C_n V_{\mathrm{tot}} \Ucal_{\dom}.
\ee
\end{lemma}

\begin{proof}
By the velocity estimate in~\eqref{eq:relative-wall-remainders}, we have
\be
 - \del_t(G(-V,\vb))= 2 \sum_A(w_A\cdot V)C_A^2e^{-2w_A\cdot\va}
 + \Obig_n(|V|\Phi_{2,\mathrm{rel}}\Ucal_{\dom}).
\ee
On the restricted chamber, $w_A\cdot V$ is comparable to $V_{\mathrm{tot}}$ by~\autoref{prop:part-cone}. Also $|V|\lesssim_n V_{\mathrm{tot}}$ since $V$ is future timelike. The result follows by absorption.
\end{proof}

\begin{proof}[Proof of~\autoref{prop:basic-bounds-integrable}]
We integrate the differential squeezing estimate~\eqref{bound-NGVb-corr} in time, then use the future timelike character of both vectors and~\autoref{lem:fut-u} below. The velocity equation and its relative error bound imply the second assertion.
\end{proof}

\begin{proof}[Proof of~\autoref{prop:basic-bounds-lower-velocity-rolling}]
\noindent{\bf 1.} \emph{Comparison with the initial and mean velocities.} Since $-G(V,V)\geq1/2$, the reverse Cauchy--Schwarz inequality gives
\bse
\be
 \Ucal_{\dom}\leq -G(\vb,\vb)\leq 2G(-V,\vb)^2.
\ee
Thus the differential squeezing estimate~\eqref{bound-NGVb-corr} bounds $\del_t(G(-V,\vb)^{-1})$ by a dimensional constant, giving the lower bound. Monotonicity also implies
\be
  G(-V,\va(t) - \va(t_0))= \int_{t_0}^tG(-V,\vb) \, ds
 \geq (t-t_0)G(-V,\vb(t)).
\ee
\ese
The normalization $\Vtot=1$ and the restricted chamber condition of~\autoref{prop:part-cone} give $|V|^2=1+G(V,V)<1/2$. By~\autoref{prop:basic-bounds-timelike}, $|\vb|\leq\vbtot$. Thus $G(-V,\vb)=\vbtot-\sum_i V^i\vb^i$ lies between $(1-1/\sqrt2)\vbtot$ and $(1+1/\sqrt2)\vbtot$. Integrating the lower bound in~\eqref{eq:rolling-velocity-comparison} gives the logarithmic lower bound for $\vatot$, with a constant depending on the initial velocity.

\bse
\vskip.2cm
\noindent{\bf 2.} \emph{An explicit upper bound.}
On the ray of~\autoref{prop:part-cone} we take $V_*^i=2(i+1)/((n-1)(n+3))$. Then $(V_*)_{\rm tot}=n/(n-1)$ and~\autoref{lem:basic-bounds-nb} applies without normalization. Since the mean of the $V_*^i$ is $1/(n-1)$, we have
\be
 G(-V_*,\vb)-\vbtot
 =-\sum_{i=1}^n\Big(V_*^i-\frac1{n-1}\Big)\Big(\vb^i-\frac{\vbtot}{n}\Big).
\ee
Future causality gives $\sum_i(\vb^i-\vbtot/n)^2\leq(n-1)\vbtot^2/n$. Since $\sum_i(2i-n-1)^2=n(n^2-1)/3$, the Cauchy--Schwarz inequality yields
\be
 |G(-V_*,\vb)-\vbtot|\leq\frac{\sqrt{(n+1)/3}}{n+3}\vbtot\leq\frac15\vbtot,\qquad n\geq3 .
\ee
By the differential squeezing estimate~\eqref{bound-NGVb-corr} we obtain
\be
 \frac45\vbtot(t)\leq G(-V_*,\vb(t))\leq G(-V_*,\vb(t_0))\leq\frac65\vbtot(t_0).
\ee
This proves the velocity bound in~\eqref{eq:explicit-velocity-compression}. We integrate $\del_t\vatot=\vbtot$ to obtain the bound on $\vatot$.
\ese
\end{proof}

\subsection{Hyperboloidal time and decay of the potential}
\label{subsec:rho-concavity}

\paragraph{Hyperbolic projection and arclength.}

Under the assumptions of~\autoref{prop:basic-bounds-timelike}, along any normal flow line, the normalized position $\va^{\text{unit}}\coloneqq\va/\rho$ belongs to the future unit hyperboloid. Since $\del_t\va=\vb$ and $\rho\del_t\rho=-G(\va,\vb)$, its hyperbolic speed satisfies
\bel{eq:rolling-hyperbolic-speed}
 G(\del_t\va^{\text{unit}},\del_t\va^{\text{unit}})=\frac{G(\vb,\vb)+(\del_t\rho)^2}{\rho^2}\leq\frac{(\del_t\rho)^2}{\rho^2}.
\ee
Since $\del_t\rho>0$, the arclength $s$ of the projected curve satisfies the following \niceword{hyperbolic length bound} for $\underline t\leq \overline t$ on the line
\bel{eq:rolling-hyperbolic-length}
 s(\overline t)-s(\underline t)=\int_{\underline t}^{\overline t}\sqrt{G(\del_t\va^{\text{unit}},\del_t\va^{\text{unit}})}\,dt\leq\log\frac{\rho(\overline t)}{\rho(\underline t)}.
\ee
Equality holds in the model with null velocity considered in~\autoref{sec:solid}.

\paragraph{Hyperboloidal time and pointwise decay.}

We recover the quadratic functional of the dominant billiard. Its evolution no longer has an exact sign, but the error is controlled by the rolling parameters. The resulting bounds quantify the decay of the dominant brackets.

\begin{proposition}[Hyperboloidal time and decay of the wall brackets]\label{prop:rolling-rho-decay}
Under the assumptions of~\autoref{prop:basic-bounds-integrable}, along every normal flow line one has on each finite interval the \niceword{hyperboloidal time estimate}
\bel{eq:hyperboloidal-time-identity}
 \Big|\del_t(\rho\del_t\rho)-2 \sum_A(1-w_A\cdot\va)C_A^2e^{-2w_A\cdot\va} \Big|
 \lesssim_n (1+|\va|)\Phi_{2,\mathrm{rel}}\Ucal_{\dom}.
\ee
For decay on an infinite line, assume~\eqref{eq:triple-bracket-decay} and the relative error bound
\bel{eq:asymptotic-decay-conditions}
 \sup_{t\geq t_0}(1+t)^2 \Phi_{2,\mathrm{rel}}(t)<+\infty.
\ee
Then at late times one has
\be
 \rho^2 \lesssim 1+t, \qquad (\del_t\rho)^2 \lesssim (1+t)^{-1}, \qquad
 e^{-2w_A\cdot\va} \lesssim e^{2 \hstop}(1+t)^{-1},
\ee
and $\rho\del_t\rho$ has a finite limit. Moreover, one has
\be
 \int_{t_0}^{+ \infty} \sum_A |w_A\cdot\va|C_A^2e^{-2w_A\cdot\va} \,dt<+ \infty.
\ee
\end{proposition}
\phantomsection\label{rates:use:5636}

\paragraph{Lower bound on the hyperboloidal time.}
To prove the preceding proposition, we first obtain a lower bound on the hyperboloidal time from the compression condition.

\begin{lemma}[Lower bound on hyperboloidal time from compression]
Under the assumptions of~\autoref{prop:basic-bounds-timelike}, along every normal flow line, one has
\be
 \rho^2(t)\geq-G(\va(t_0),\va(t))\gtrsim\vatot(t)\geq\hcomp(t).
\ee
\end{lemma}
\begin{proof}
Since $\va(t)-\va(t_0)$ is future causal and $\va(t)$ is future timelike, the first inequality holds. We choose $c>0$ so that $\va(t_0)-c\barreV$ is future timelike. Then $-G(\va(t_0),\va(t))\geq c(n-1)\vatot(t)$.
\end{proof}

\begin{proof}[Proof of~\autoref{prop:rolling-rho-decay}]
\noindent{\bf 1. \it Quadratic functional.}
We differentiate $\rho\del_t\rho=-G(\va,\vb)$ and use the two relative error estimates in~\eqref{eq:relative-wall-remainders}. This gives~\eqref{eq:hyperboloidal-time-identity} on any finite interval. We work also in the weaker case of~\autoref{prop:basic-bounds-timelike}, where~\eqref{eq:rolling-wall-bound} gives $w_A\cdot\va\geq-\hstop-\frac12\log(2n^2)$. Also $|\va|\lesssim1+t$ by the velocity bound~\eqref{eq:explicit-velocity-compression}. Writing $Y\coloneqq\rho\del_t\rho$, the identity yields $\del_tY\lesssim_n(1+ \hstop)\Ucal_{\dom}+(1+|\va|)\Phi_{2,\mathrm{rel}}\Ucal_{\dom}$. Since the relative error bound~\eqref{eq:asymptotic-decay-conditions} bounds $(1+t)\Phi_{2,\mathrm{rel}}(t)$, integration using~\autoref{prop:basic-bounds-integrable} and monotonicity of $\hstop$ gives $Y\lesssim1+ \hstop$. The constants here and below may depend on the initial data on the given line and on the rate bounds. The lower bound on $\rho^2$ just established and the reverse Cauchy--Schwarz inequality together with~\eqref{eq:triple-bracket-decay} give
\be
 \max_A W_A\leq e^{2 \hstop} \Ucal_{\dom} \leq e^{2 \hstop}(\del_t\rho)^2
 \lesssim \frac{e^{2 \hstop}(1+ \hstop)^2}{\hcomp} \to0.
\ee
Consequently all wall heights exceed one at late times. The positive part of the derivative of $\rho\del_t\rho$ is then bounded by $C(1+t)\Phi_{2,\mathrm{rel}}\Ucal_{\dom}$, which is integrable. Positivity of $\rho\del_t\rho$ implies integrability of the negative part as well. Hence this quantity converges, and the displayed identity yields the desired weighted integrability.

\vskip.2cm
\noindent{\bf 2. \it Concavity estimate.}
Fix a sufficiently late $t_*$. Since $Y$ is bounded, $\del_t(\rho^2)= 2Y$ gives $\rho^2 \lesssim1+t$. For $t_*\leq s\leq t$, the upper bound on the derivative gives
\bse
\be
 Y(t)\leq Y(s)+C\int_s^t(1+u)\Phi_{2,\mathrm{rel}}(u)\Ucal_{\dom}(u) \, du .
\ee
We integrate in $s$ and change the order of integration. Since $(u-t_*)(1+u)\leq(1+u)^2$, the relative error bound~\eqref{eq:asymptotic-decay-conditions} and the integrated squeezing estimate~\eqref{intUdomplus} give
\be
 (t-t_*)Y(t)\lesssim\rho^2(t)+ \int_{t_*}^t(u-t_*)(1+u)\Phi_{2,\mathrm{rel}}(u)\Ucal_{\dom}(u) \, du
 \lesssim\rho^2(t)+1 .
\ee
\ese
We multiply the last inequality by $Y(t)/\rho^2(t)$. Since $Y$ is bounded and $\rho^2(t)\geq\rho^2(t_*)>0$, this gives $(\del_t\rho)^2=Y^2/\rho^2 \lesssim(1+t)^{-1}$ at late times. The bound for the brackets follows from the pointwise comparison~\eqref{eq:wall-potential-comparison} and the reverse Cauchy--Schwarz inequality.
\end{proof}

\paragraph{Monotonicity on a finite interval.}
When the wall heights are nonnegative, adding a decreasing velocity component to $\rho\del_t\rho$ gives an upper bound in terms of the initial data alone. We separate the geometric estimate, which also applies without any smallness assumption on the errors.

\begin{lemma}[Monotonicity of the shifted radial quantity and bounds from ridge separation]\label{lem:global-ridge-squeezing}
Along a normal flow line on $[t_0,t_{\rm f}]$, put $z_A=w_A\cdot\va$, $U_A=C_A^2e^{-2z_A}$, $\Ucal_{\dom}=\sum_AU_A$ and $Y=-G(\va,\vb)=\rho\del_t\rho$ for $\rho>0$.
\bei
\item Assume the hypotheses of~\autoref{prop:basic-bounds-integrable}, $z_A\geq0$ for every $A$ and $(1+|\va|)\Phi_{2,\mathrm{rel}}\leq D$ with $D$ independent of $t_{\rm f}$. Fix $V_0\in\Chamberred(w)$ with $(V_0)_{\rm tot}=1$. For $V=\lambda V_0$ with $\lambda$ as in~\eqref{eq:rolling-choice-lambda}, the function $F_V=Y+G(-V,\vb)$ is decreasing and one has
\bel{eq:rolling-shifted-monotonicity}
 0<Y(t)\leq F_V(t)\leq F_V(t_0)=G(-\va(t_0)-V,\vb(t_0)),\qquad \rho^2(t)\leq \rho^2(t_0)+2(t-t_0)F_V(t_0).
\ee
\item For $3\leq n\leq9$, the fundamental rolling conditions of~\autoref{def:pointwise-rolling-regime} and future causality of $\vb$ suffice for the \niceword{geometric bounds under ridge separation}
\bel{eq:geometric-ridge-bounds}
 \rho^2\gtrsim_n\vatot\fsub(\vatot),\qquad Y\gtrsim_n\vbtot\fsub(\vatot).
\ee
Under both sets of hypotheses one therefore has
\bel{eq:squeezing-global-ridge}
 \vatot\lesssim\frac{1+t}{\fsub(\vatot)}\leq\frac{1+t}{\hsub(t)},\qquad
 \vbtot\lesssim\frac{1}{\fsub(\vatot)}\leq\frac{1}{\hsub(t)} .
\ee
The constants in~\eqref{eq:squeezing-global-ridge} depend only on $n$, $D$ and initial upper bounds on position and speed.
\eei
\end{lemma}
\phantomsection\label{rates:use:5700}

The upper bounds on velocity and compression~\eqref{eq:explicit-velocity-compression} give $|\va(t)|\leq\vatot(t)\lesssim 1+t$. Thus a uniform bound on $(1+t)\Phi_{2,\mathrm{rel}}(t)$ suffices for the choice of $D$. The relative error bound~\eqref{eq:asymptotic-decay-conditions} implies this bound. Unlike the monotonicity of $F_V$, the decay in~\autoref{prop:rolling-rho-decay} allows initially negative wall heights.

\begin{proof}
\bse
\noindent{\bf 1.} \emph{Monotonicity.}
Since $\del_t\va=\vb$, we have $\del_tY=-G(\vb,\vb)-G(\va,\del_t\vb)$. By the hyperboloidal time estimate~\eqref{eq:hyperboloidal-time-identity} and the differential squeezing estimate~\eqref{bound-NGVb-corr}, we obtain
\be
 \del_t Y+2\sum_A z_A U_A\leq(2+C_nD)\Ucal_{\dom},\qquad
 \del_t F_V+2\sum_A z_AU_A\leq(2+C_nD-\lambda c_n)\Ucal_{\dom}.
\ee
Here we used $\del_t(G(-V_0,\vb))\leq-c_n\Ucal_{\dom}$ since $(V_0)_{\rm tot}=1$. We choose $\lambda$ independently of $t_{\rm f}$ so that
\bel{eq:rolling-choice-lambda}
 \lambda>\max\Big(\frac{2+C_nD}{c_n},\frac1{\min_A(w_A\cdot V_0)}\Big).
\ee
Then $w_A\cdot V>1$ for each $A$ and $\del_t F_V\leq0$ since $z_A\geq0$. Both $G(-V,\vb)$ and $Y$ are positive by future timelikeness. Integrating $\del_t(\rho^2)=2Y$ gives~\eqref{eq:rolling-shifted-monotonicity}.
\ese

\vskip.2cm
\noindent{\bf 2.} \emph{Geometry of the chamber.}
We expand $\va=\sum_A z_Aw^A$ in the dual basis of~\autoref{lem:edge-basis}. The edges are future causal by~\autoref{prop:chamber-future}. Thus $-G(w^A,w^B)\geq0$, with a positive lower bound depending only on $n$ for $A\ne B$ since distinct edges are linearly independent. For each $A$, applying the ridge inequality to two other walls gives $\sum_{B\ne A} z_B\geq2\fsub(\vatot)$. We multiply by $z_A\geq0$ and sum over $A$. Since $\vatot=\sum_A z_A(w^A)_{\rm tot}\asymp_n\sum_A z_A$, this gives $\rho^2=-\sum_{A,B}z_Az_B G(w^A,w^B)\gtrsim_n\vatot\fsub(\vatot)$. Future causality of $\vb$ gives
\be
 Y\geq(\vatot-|\va|)\vbtot
 =\frac{\rho^2\vbtot}{\vatot+|\va|}\gtrsim_n \vbtot\fsub(\vatot).
\ee
Finally we combine~\eqref{eq:rolling-shifted-monotonicity} and~\eqref{eq:geometric-ridge-bounds}, using $\fsub(\vatot)\geq\hsub(t)$. By~\autoref{prop:part-cone} the normalized $V_0$ has $\min_A(w_A\cdot V_0)>1/(2n^2)$, so we can take $\lambda$ depending only on $n$ and $D$.
\end{proof}

\paragraph{Counting entrances by the distance to the other walls.}
We count every entrance in~\autoref{def:billiard-decomposition}, whether a turn has occurred or not. The curve either moves a definite distance on the scale of the ridge thickness or returns to the same wall as the entrance level increases.

\begin{lemma}[Number of wall encounters up to a given time]\label{lem:ridge-entrance-count}
Under both sets of hypotheses of~\autoref{lem:global-ridge-squeezing}, on the reference line labelled $x_*$ of a pointed rolling development at order two, one has
\bse
\be
 \qnum(t)\leq C_*+C_n\int_{t_0}^t
 \frac{\vatot(u)}{\fsub(\vatot(u))}\,d\log\rho(u).
\ee
Here $C_*$ depends on the initial bounds and the admissibility estimates. The integral is bounded by
\be
 C_n\Bigl(\frac{\rho^2(t_0)}{t_0}+2F_V(t_0)\Bigr)
 \sup_{t_0\leq u\leq t}\frac{u}{\hsub(u)^2}
 \log\frac{\rho(t)}{\rho(t_0)} .
\ee
\ese
When $u/\hsub(u)^2$ is nondecreasing, one may take its value at $t$. This holds in particular for $\hsub(u)=1+c(2+u)^{1/6}$ with $c>0$.
\end{lemma}

The count of reflected minima in~\autoref{prop:linear-rolling-reflections} below instead uses a radial band and a depth bound. For the rates and passage estimates of~\autoref{lem:weighted-entrances} below we obtain the sharper count $\qnum(t)\lesssim1+\rho(t)^{1/3}$. The count for a solid billiard in~\autoref{prop:solid-bounce-count} below uses the prescribed hyperbolic separation at collisions.

\begin{proof}
\noindent{\bf 1.} \emph{Leaving the neighborhood of a wall.}
We write $f(u)=\fsub(\vatot(u))$ and $z_A=w_A\cdot\va$. Let $l,l'$ be consecutive entrances, the first against $A$. If $z_A(v)\geq f(v)$ for some $v\in[l,l']$, the integral on $[l,v]$ is bounded below by a positive dimensional constant. Indeed $\vatot/f\gtrsim_n1$ by~\eqref{eq:geometric-ridge-bounds}, which suffices if $\rho(v)\geq2\rho(l)$. Otherwise we have
\be
 \frac{z_A(l)}{\rho(l)}\leq\frac{2f(v)}{3\rho(v)},\qquad
 \frac{z_A(v)}{\rho(v)}\geq\frac{f(v)}{\rho(v)} .
\ee
Since $f(v)/\rho(v)\lesssim_n1$, the hyperbolic distance to the wall, $\operatorname{arcsinh}(z_A/(\sqrt2\,\rho))$, has increased by at least $c_n f(v)/\rho(v)$. We apply the length bound~\eqref{eq:rolling-hyperbolic-length} and use $\vatot(u)/f(u)\geq\rho(v)/(2f(v))$ on $[l,v]$. This case includes every change of wall by ridge separation at $l'$.

\vskip.2cm
\noindent{\bf 2.} \emph{Returning without leaving.}
In the remaining case we let $r$ be the exit between $l$ and $l'$. We have $\del_t z_A(r)\geq0$ by the exit rule. On $[r,l']$ each other height exceeds $f$, so we obtain
\bse
\be
 \del_t^2z_A\geq-Ce^{-3\hsub/2}.
\ee
Indeed, $\Xi_{\vS}^2\leq\Phi_{2,0}\lesssim e^{\hsub/2-4\hstop}$ by~\eqref{eq:rolling-parameter-bounds}. The active term is nonnegative, and each other contribution is $\Obig(\Xi_{\vS}^2e^{-2\hsub})$. In~\eqref{eq:relative-wall-remainders} we use $W_B\leq1$ and boundedness of $\Ucal_{\dom}$ to bound the remainder by $C\Phi_{2,0}e^{2\hstop-2\hsub}\lesssim e^{-3\hsub/2}$. If $\hsub(l')\leq3\hsub(r)/2$, then $\log l'\leq3\hsub(r)/8$ at late times by~\eqref{hsub-is-big}. We conclude that
\be
 \hsub(r)/6\leq z_A(r)-z_A(l')\leq C(l'-r)^2e^{-3\hsub(r)/2}=o(1),
\ee
\ese
a contradiction. These disjoint intervals therefore contribute at most $C_*+C\log(\hsub(t)/\hsub(t_0))$ entrances. On the initial compact interval the speed bound and the gap between switching levels give a uniform positive lower bound for the duration of a complete bounce. Since $\hsub(t)\leq f(t)\lesssim_n\rho(t)$, the logarithm is absorbed by the initial constant and the integral. Each exit requires a distinct entrance. The entrance bound plus one therefore controls $\qnum(t)$, even during an unfinished bounce.

\vskip.2cm
\noindent{\bf 3.} \emph{Dependence on the initial data.}
By~\eqref{eq:geometric-ridge-bounds} we have $\vatot/f\lesssim_n\rho^2/\hsub^2$, and~\eqref{eq:rolling-shifted-monotonicity} gives
\be
 \sup_{t_0\leq u\leq t}\frac{\rho^2(u)}u
 \leq\frac{\rho^2(t_0)}{t_0}+2F_V(t_0).
\ee
This proves the second bound. The sign of $1-2u\del_u\hsub/\hsub$ determines whether the ratio increases. The stated power law makes it positive, whereas monotonicity of $\hsub$ alone does not determine it.
\end{proof}

\paragraph{Duration of a Kasner epoch and the next bounce.}
To estimate the time spent approaching a wall we need a bound before the next exit is known to exist. We compare two wall heights at an intermediate time between the start of the Kasner epoch and the time under consideration. The position and the velocity may concentrate near different null edges in dimension $n=9$. We choose the two walls outside both exceptional directions.

\begin{proposition}[Duration of a Kasner epoch and a possibly interrupted bounce]\label{prop:finite-passage}
Let $3\leq n\leq9$. On a finite pointed rolling development assume the rolling bounds at order two and both sets of hypotheses of~\autoref{lem:global-ridge-squeezing}, the initial Kasner condition $w_B\cdot\va(t_0,x)>\fsub(\vatot(t_0,x))$ for every $B$ and $x\in\Mcal_{t_0}$, $\hsub(t)\gtrsim t^\eta$ for some $\eta>0$, and polynomial bounds on $\Xi_{\va},\Xi_{\vS},R_\infty^{-1}$ and $e^{\hstop}$ at order two. Suppose $\fsub(y)\gtrsim\sqrt y$ for large $y$. Let $t\geq t_{2q}$ lie in the Kasner epoch starting at $t_{2q}$ or in the following bounce, up to and including its exit if reached. Then one has
\bel{eq:finite-passage}
 \vbtot(t_{2q},x_*)(t-t_{2q})+\int_{t_0}^t\sup_{\Mcal_u}\vbtot(u,\cdot)\,du\leq C t_{2q},
 \qquad 2+t\leq C t_{2q}^2 .
\ee
The constant depends only on the dimension, the initial time, the initial bounds and the stated quantitative bounds, independently of the observation time and the number of passages.
\end{proposition}
The lower bound on $\fsub$ in Step~{\bf 3} is unnecessary for the estimate of the discarded forces alone.
\phantomsection\label{rates:use:5797}

\begin{proof}
\noindent{\bf 1.} \emph{Squeezing from the start of the Kasner epoch to time $t$.}
We work at $x_*$ and first take $t_{2q}$ sufficiently late. Write $v=\vbtot(t_{2q})$, $M_{\rm in}=\max(\sqrt{t_{2q}},\vatot(t_{2q}))$ and $H=v(t-t_{2q})$. Choose $A$ to be the active wall if the entrance has occurred, and any wall otherwise. On $[t_{2q},t]$ all other heights are at least $\hsub/3$. Since $\Phi_{2,0}e^{2\hstop-2\hsub}=\Phi_2e^{-2\hstop-3\hsub/2}$ and $\Phi_2$ is bounded by admissibility, for every fixed $m$ the relative error estimate~\eqref{eq:relative-wall-remainders}, the inactive heights and the polynomial coefficient bounds give
\bse
\be
 \del_u\vb=2U_Aw_A+\Obig((2+u)^{-m}),\qquad
 G(\vb,\vb)=-2U_A+\Obig((2+u)^{-m}),\qquad U_A=C_A^2W_A.
\ee
We identify the normal with its raised vector and write $R_A V=V-(w_A\cdot V)w_A$ for the reflection. Pairing with the fixed future timelike vector $V+R_AV$ orthogonal to this normal, where $V\in\Chamberred(w)$, gives $\vbtot(u)\asymp v$ by causality and the lower bound $v\gtrsim(2+t_{2q})^{-1}$ from~\eqref{eq:rolling-velocity-comparison}, which dominates the integrated error. The squeezing bounds~\eqref{eq:squeezing-global-ridge} give
\be
 (2+t)^\eta\lesssim\hsub(t)\lesssim v^{-1}\lesssim t_{2q} .
\ee
The upper bound on $t$ is polynomial in $t_{2q}$, so integrating a rapidly decreasing error preserves decay to every order. The shifted monotonicity~\eqref{eq:rolling-shifted-monotonicity} and the geometric bounds~\eqref{eq:geometric-ridge-bounds} also give
\be
 v\fsub(\vatot(u))\lesssim Y(u)\leq F_V(t_{2q})\lesssim M_{\rm in}v,\qquad t_{2q}\leq u\leq t,
\ee
\ese
with $V$ scaled as in~\autoref{lem:global-ridge-squeezing}. In particular $\hsub(u)\lesssim M_{\rm in}$ throughout the passage.

\vskip.2cm
\noindent{\bf 2.} \emph{Negative wall velocities.}
The duration bound is immediate if $H<t_{2q}$, so we assume $H\geq t_{2q}$ in Steps~2 and~3. We put $p=\vb(t_{2q})/v$. We claim that
\bse
\bel{eq:finite-negative-speeds}
 \max_B(-w_B\cdot p)_+\lesssim M_{\rm in}/H .
\ee
For $B\ne A$ the mixed wall product is nonpositive. Twice integrating the velocity equation yields
\be
 0\leq w_B\cdot\va(u)\leq w_B\cdot\va(t_{2q})+(u-t_{2q})v\, w_B\cdot p+\Obig(t_{2q}^{-m})
\ee
for every fixed $m$, proving the claim at $u=t$. This also applies to $A$ up to the entrance, since the free force is rapidly decreasing.

Suppose now that $w_A\cdot p<0$ and the entrance is reached. The preceding free estimate and the bounce threshold give $0\leq w_A\cdot\va\lesssim M_{\rm in}$ on $[t_{2q},t]$. The tangential velocity $P_A\vb=\vb-(w_A\cdot\vb)w_A/2$ is constant up to $\Obig(t_{2q}^{-m})$. Since $G(w_A,w_A)=2$ and the initial height is at least $\hsub(t_{2q})/3$, the constraint implies
\be
 (w_A\cdot\vb)^2+4U_A=-2G(P_A\vb,P_A\vb)+\Obig(t_{2q}^{-m})
 =(w_A\cdot\vb(t_{2q}))^2+\Obig(t_{2q}^{-m}).
\ee
Using $w_A\cdot\del_u\vb=4U_A+\Obig(t_{2q}^{-m})$ and integrating by parts, we obtain
\be
 \int_{t_{2q}}^t\big((w_A\cdot\vb)^2+4U_A\big)\,du =\Big[(1+w_A\cdot\va)(w_A\cdot\vb)\Big]_{t_{2q}}^t -4\int_{t_{2q}}^t(w_A\cdot\va)U_A\,du+\Obig(t_{2q}^{-m}).
\ee
\ese
Consequently $(t-t_{2q})(w_A\cdot\vb(t_{2q}))^2\lesssim M_{\rm in}|w_A\cdot\vb(t_{2q})|+\Obig(t_{2q}^{-m})$. Multiplying by $t-t_{2q}$ and solving the quadratic inequality gives $(t-t_{2q})|w_A\cdot\vb(t_{2q})|\lesssim M_{\rm in}$. This proves~\eqref{eq:finite-negative-speeds} without dividing by the entrance speed or requiring a completed turn.

\vskip.2cm
\noindent{\bf 3.} \emph{Two wall heights at an intermediate time.}
For a chamber vector $Z=\sum_B (w_B\cdot Z)w^B$ with $w_B\cdot Z\geq0$, we take an index $I$ of a largest coefficient. The edge pairings of~\autoref{lem:edge-basis} give
\bse
\be
 -G(Z,Z)\gtrsim_n Z_{\rm tot}\sum_{B\ne I}w_B\cdot Z .
\ee
If $w^I$ is timelike, the left-hand side also controls $Z_{\rm tot}^2$. Thus we may always take the exceptional index to be a null edge, since in the timelike case all coefficients satisfy the desired bound.

As $\rho^2(t_{2q})\lesssim t_{2q}$, all but at most one height $w_B\cdot\va(t_{2q})$ are $\Obig(t_{2q}/M_{\rm in})$, with no exception needed if $\vatot(t_{2q})\leq\sqrt{t_{2q}}$. For the velocity,~\eqref{eq:finite-negative-speeds} puts $p+C(M_{\rm in}/H)V$ in the chamber for a fixed sufficiently large $C$. Its total component is comparable to one since $M_{\rm in}\lesssim t_{2q}\leq H$. Its negative Lorentzian square is $\Obig(M_{\rm in}/H)$ since $-G(p,p)$ is smaller than every inverse power of $t_{2q}$ at the free time and $H$ grows at most polynomially in $t_{2q}$. Subtracting the shift shows that $|w_B\cdot p|\lesssim M_{\rm in}/H$ outside at most one null index.

There is just one null index for $3\leq n\leq8$ and two for $n=9$. Hence two distinct indices $B,C$ satisfy both bounds. We evaluate at
\be
 u=t_{2q}+\lambda(t-t_{2q}),\qquad \lambda=t_{2q}/M_{\rm in}^2\leq1 .
\ee
For each selected wall $B$ we have $w_B\cdot\va(u)\lesssim t_{2q}/M_{\rm in}+\lambda M_{\rm in}\lesssim t_{2q}/M_{\rm in}$ by Step~2, unless $u$ lies in a bounce against that wall. If one selected wall is active at $u$, its height is at most $2\hsub(u)/3\leq2\fsub(\vatot(u))/3$, so the other height still controls $\fsub(\vatot(u))$ by ridge separation. In both cases we find
\bel{eq:finite-ridge-intermediate}
 \sqrt{\lambda H}\lesssim\sqrt{\vatot(u)}\lesssim\fsub(\vatot(u))\lesssim t_{2q}/M_{\rm in} .
\ee
\ese
Here the first inequality follows by integration of $\vbtot\asymp v$. Since $\lambda=t_{2q}/M_{\rm in}^2$, we conclude that $H\lesssim t_{2q}$.

\vskip.2cm
\noindent{\bf 4.} \emph{Uniformity in the observation time.}
The bound on $H$ and $v^{-1}\lesssim t_{2q}$ give $2+t\lesssim t_{2q}^2$. For $t_{2q}$ below the fixed late threshold, either $t$ precedes that threshold or we start the timelike pairing of Step~1 at the threshold, possibly inside the bounce. The same velocity comparison there and the lower growth rate of $\hsub$ give a uniform upper bound on $t$ in this case. Finally, by~\autoref{prop:rolling-spatial-fluctuations} the spatial oscillation of $\vbtot$ is $\Obig(\deltab r/R_\infty)$, integrable by~\eqref{int-ell}, the polynomial bound on $R_\infty^{-1}$ and the power lower bound on $\hsub$. Since the speed is bounded up to $t_{2q}$ and comparable to $v$ thereafter for late $t_{2q}$, we obtain
\be
 \int_{t_0}^t\sup_{\Mcal_u}\vbtot(u,\cdot)\,du
 \leq C+\int_{t_0}^t\vbtot(u,x_*)\,du\lesssim t_{2q}+H\lesssim t_{2q}.\qedhere
\ee
\end{proof}

\paragraph{The volume exponent up to the next exit.}
We need a bound in terms of the time at which the cutoff was fixed. Write $D_q=t_{2q}$. Under the hypotheses of~\autoref{prop:finite-passage}, up to any observation $t$ in that passage, the two choices in~\eqref{eq:single-ridge-law} give
\bel{eq:passage-size-ridge}
 \sup_{\Mcal_t}\vatot(t,\cdot)+\int_{t_0}^t\sup_{\Mcal_u}\vbtot(u,\cdot)\,du
 \lesssim
 \begin{cases}
 D_q^{1/(\gamma(1+\gamma))},&\text{power law},\\
 \sqrt{D_q}\,(\log D_q)^{3\beta/2},&\text{logarithmic thickness}.
 \end{cases}
\ee
Indeed at the start, $\vatot\fsub(\vatot)\lesssim D_q$ gives $M_{\rm in}\lesssim D_q^{1/(1+\gamma)}$ or $M_{\rm in}\lesssim \sqrt{D_q}\,(\log D_q)^{\beta/2}$. Step~{\bf 1} above gives $\fsub(\vatot(t,x_*))\lesssim M_{\rm in}$ after division by the positive initial speed. Inverting the thickness gives the two bounds at $x_*$, since $\log t\lesssim\log D_q$ by~\eqref{eq:finite-passage}. To pass to the entire ball, integrate $\del_u\vatot=\vbtot$ along the fixed spatial labels. By nestedness, both terms on the left are bounded separately by
\be
 \vatot(t,x_*)+\operatorname{osc}_{\Mcal_{t_0}}\vatot(t_0)
       +\int_{t_0}^t\operatorname{osc}_{\Mcal_u}\vbtot(u)\,du .
\ee
The integral is bounded by Step~{\bf 4}. For the initial data scaled by $L$ in Part~II, $t_0\asymp L^2$, $\vatot(t_0)=O(L)$, $\rho^2\asymp 2+t$ and $Y\asymp1$ on the provisional interval. These bounds give the same argument uniformly in $L$. In fact $Y\leq2\vatot\vbtot$ gives the lower speed bound in Step~{\bf 1}, and the errors and the oscillation integral are uniform under the polynomial bounds at order two. This comparison uses the position and velocity only up to $t$.
For $\fsub(y)\asymp y^\gamma$, comparison with $(2+t)^{1/s}$ at the observation time only requires $\gamma\geq s-1$ in this calculation. Comparison with $D_q^{1/s}$ throughout the passage uses $\gamma(1+\gamma)\geq s$, with a strict gain when $\gamma(1+\gamma)>s$. Logarithmic thickness gives a strict gain for every fixed $1<s<2$.

\paragraph{Normal velocity at a moving entrance level.}
Under the assumptions of~\autoref{prop:finite-passage}, let $t_{2q}$ start a Kasner epoch, $t_i=t_{2q+1}$ denote entry at wall $A$ and $z=w_A\cdot\va$ at $x_*$. For every fixed $m$, integration of the free acceleration gives
\bse
\be
 -(t_i-t_{2q})\del_t z(t_i)=z(t_{2q})-\hsub(t_i)/3+\Obig_m(t_{2q}^{-m}),\qquad
 (t_i-t_{2q})\vbtot(t_i)\lesssim\vatot(t_i).
\ee
At the first entrance or after a change of wall, $z(t_{2q})\geq\fsub(\vatot(t_{2q}))$ by the initial condition or ridge separation. In these cases a gap $z(t_{2q})-z(t_i)\gtrsim\fsub(\vatot(t_i))$, ensured for instance by $\fsub(\vatot(t_i))\leq2\fsub(\vatot(t_{2q}))$, gives for late $t_{2q}$ $-\del_t z(t_i)\gtrsim\vbtot(t_i)\fsub(\vatot(t_i))/\vatot(t_i)$.

Even for a rapidly growing threshold, a drop to $z(t_i)/2$ or a completed bounce gives
\be
 |w_A\cdot\vb(t_i)|\gtrsim\frac{\vbtot(t_{2q})}{t_{2q}}\max\big(z(t_{2q}),\hsub(t_i)\big).
\ee
\ese
For $z(t_{2q})\geq2z(t_i)$ we use the free flight identity. Otherwise the height changes by at least $z(t_i)/2$ during the bounce, where $|\del_t z|\leq|\del_t z(t_i)|+\Obig_m(t_{2q}^{-m})$ by the tangential projection and constraint in Step~{\bf 2} of~\autoref{prop:finite-passage}. In either case the elapsed time is $\Obig(t_{2q}/\vbtot(t_{2q}))$ by~\eqref{eq:finite-passage}. We distinguish a sufficient gap on the preceding flight from a change of height between the entrance and the current time.

We apply the moving entrance condition~\eqref{eq:triple-entrance} with $x$ and $y$ the volume exponents at the start of the free flight and at the last time under consideration. It limits the increase in the threshold during a short flight.
\begin{proposition}[Normal speed at a moving entrance level]\label{prop:moving-entrance}
Under the hypotheses of~\autoref{prop:finite-passage}, assume that $\hsub$ is eventually concave and satisfies~\eqref{eq:triple-entrance}. Let $\mu_\diamond$ be the normal speed parameter at $t_i$ from~\autoref{def:frozen-single-wall}. For all sufficiently late $t_{2q}$ one has the following estimates.
\bei
\item If $z(t_{2q})\geq 2z(t_i)$, or as soon as the height has fallen to $z(t_i)/2$ or risen to $3z(t_i)/2$ during this bounce, one has
\bel{eq:entry-free-time}
 \mu_\diamond\geq |w_A\cdot\vb(t_i)|
 \gtrsim\frac{\fsub(\vatot(t_{2q}))}{t_i-t_{2q}}
 \gtrsim\frac{\vbtot(t_i)\hsub(t_i)}{\vatot(t_i)}
 \gtrsim\frac{\del_t\hcomp(t_i)\hsub(t_i)^2}{1+t_i}.
\ee
 The sign is incoming if $z(t_{2q})\geq2z(t_i)$ or the height has already dropped to $z(t_i)/2$. The bound includes all completed bounces.
\item If $z(t_{2q})<2z(t_i)$, then as soon as $z$ reaches $\fsub(\vatot(t_i))$ one has
\bel{eq:entry-ridge-time}
 |w_A\cdot\vb(t_i)|\gtrsim\frac{\vbtot(t_i)\fsub(\vatot(t_i))}{\vatot(t_i)} .
\ee
This level is reached before the next entrance at a different wall and on every infinite continuation satisfying the same bounds.
\eei
\end{proposition}
We apply~\eqref{eq:triple-entrance} to the volume exponents at the two ends of the flight. No lower bound on $\del_t\hsub$ is needed.
\phantomsection\label{rates:use:5928}

At entry we only know that $\del_t z(t_i)\leq\del_t\hsub(t_i)/3$. A rising threshold can therefore overtake a wall height that is itself increasing. On an interrupted passage for which neither the initial gap nor the change in height required for~\eqref{eq:entry-free-time} is available, we have $z>\hsub(t_i)/6$ throughout. We then integrate the active force directly, without dividing by the entrance speed. Indeed, $W_A\leq e^{-\hsub(t_i)/3}$, while both the time elapsed since the entrance and the coefficient bounds grow at most polynomially in $2+t_i$ by~\autoref{prop:finite-passage}. Thus the integral of $C_A^2 W_A$ is $O_m((2+t_i)^{-m})$ for every fixed $m>0$.

\begin{proof}
\noindent{\bf 1.} \emph{The preceding flight.}
If the previous wall was $B$, its height and normal velocity at exit $t_{2q}$ are $2\hsub(t_{2q})/3$ and at least $2\del_t\hsub(t_{2q})/3$, respectively. The free acceleration decays faster than any power of $t_{2q}$, and the duration is polynomial by~\eqref{eq:finite-passage}. Thus, up to entry we have the uniform bound
\be
 w_B\cdot\va(u)\geq\tfrac23\bigl(\hsub(t_{2q})+(u-t_{2q})\del_t\hsub(t_{2q})\bigr)-o(1)
 \geq\tfrac23\hsub(u)-o(1)>\tfrac13\hsub(u).
\ee
The next wall differs from $B$. Ridge separation at $t_{2q}$, or the initial Kasner condition if $t_{2q}=t_0$, gives $z(t_{2q})\geq\fsub(\vatot(t_{2q}))$.

We next justify $Y(t_{2q})\gtrsim1$ uniformly in the final time of the estimate. Fix $V_0\in\Chamberred(w)$ with total component one. On any part $I$ of the trajectory with $D\leq 2+t\leq2D$ at late times, $Y\gtrsim\vbtot\hsub\gtrsim D^{-1}$ by~\eqref{eq:geometric-ridge-bounds} and~\eqref{eq:rolling-velocity-comparison}. In~\eqref{eq:hyperboloidal-time-identity}, heights exceeding $M\log D$ contribute $O(D^{-3})$ to $\del_t\log Y$ for $M$ sufficiently large, by the polynomial bounds. The relative error has the same decay by~\eqref{eq:relative-wall-factor}. For the remaining heights we use~\eqref{bound-NGVb-corr} and $G(-V_0,\vb)\asymp_n\vbtot$ to obtain
\be
 \int_I|\del_t\log Y|\,dt
 \lesssim D^{-2}+D^{-\eta}\log D
 \log\frac{G(-V_0,\vb(\inf I))}{G(-V_0,\vb(\sup I))}
 \lesssim D^{-2}+D^{-\eta}(\log D)^2 .
\ee
The last step uses~\eqref{eq:rolling-velocity-comparison} and bounded velocity. Summation over dyadic intervals gives the claim, since at the start of the first late interval the geometric and velocity bounds give a fixed positive lower bound. Put $v=\vbtot({t_{2q}})$. Then $v\gtrsim1/\vatot({t_{2q}})$ by $Y(t_{2q})\leq2\vatot({t_{2q}})v$, and $t_{2q}\lesssim \vatot({t_{2q}})^2$ by integration of $\del_t(\rho^2)=2Y$.

\vskip.2cm
\noindent{\bf 2.} \emph{Time available for a single wall.}
Starting at $t_{2q}$, we stop at the first time after $t_i$ when $z$ reaches the fixed height $\fsub(\vatot(t_i))$, or at the observation time if earlier. From $t_i$ until this stopping time every other height is at least $\fsub(\vatot)$ by ridge separation. As in Step~{\bf 1} of~\autoref{prop:finite-passage}, pairing with a timelike vector orthogonal to $w_A$ gives $\vbtot(s)\asymp_n v$ throughout. With $V$ chosen as in~\eqref{eq:rolling-choice-lambda}, shifted monotonicity and~\eqref{eq:geometric-ridge-bounds} give
\be
 v\fsub(\vatot(s))\lesssim_n Y(s)\leq F_V(t_{2q})\lesssim_n \vatot({t_{2q}})v,\qquad
 v(s-t_{2q})\lesssim_n\vatot(s)\lesssim \vatot({t_{2q}})^2 .
\ee
Here $\vatot({t_{2q}})$ eventually exceeds the fixed size of $V$. Since $v\gtrsim 1/\vatot({t_{2q}})$, we have $s-t_{2q}\lesssim \vatot({t_{2q}})\vatot(s)\lesssim \vatot({t_{2q}})^3$. The interval is finite. We apply the threshold comparison with $x=\vatot({t_{2q}})$ and $y=\vatot(s)$. By concavity, increasing the increment $\kappa xy$ by a fixed factor increases the rise of $\hsub$ by at most that factor. Hence $\hsub(t_i)\leq\hsub(s)\lesssim\fsub(\vatot({t_{2q}}))$. At a different entrance ridge separation forces $z\geq\fsub(\vatot(t_i))$. The stopping argument uses only the history through $s$. In particular, if the fixed height is not reached, the same time bound holds at the observation time. For $r$ between entry and $s$, the constraint and the tangential projection give $u(r)^2+4U_A(r)=u(t_i)^2+4U_A(t_i)+O_m(t_{2q}^{-2m})$, where $u=\del_t z$ and $U_A(t_i)=O_m(t_{2q}^{-2m})$. Taking square roots uses no lower bound on $|u(t_i)|$. Thus $|\del_t z(s)|\leq|\del_t z(t_i)|+\Obig_m(t_{2q}^{-m})$.

\vskip.2cm
\noindent{\bf 3.} \emph{A rapidly increasing entrance level.}
For $z(t_{2q})\geq2z(t_i)$ the free flight identity gives the first lower bound directly. Otherwise $2\hsub(t_i)>3\fsub(\vatot({t_{2q}}))$. By the comparison in Step~{\bf 2} and monotonicity, we obtain
\be
 t_i-t_{2q}>\kappa \vatot({t_{2q}})\vatot(s),\qquad s-t_{2q}\lesssim t_i-t_{2q},\qquad
 \vatot(t_i)\asymp v(t_i-t_{2q}).
\ee
Indeed $v(t_i-t_{2q})\gtrsim\vatot(s)\geq\vatot(t_i)$, and the reverse bound follows by integration on the free flight.
For~\eqref{eq:rates-ridge} the explicit powers and $c_{\rm comp}^3(2+t_{2q})\leq \vatot({t_{2q}})^3$ even give $c_{\rm comp}^3(t_i-t_{2q})\geq\bigl((3/2)^6-1\bigr)\vatot({t_{2q}})^3$. In this family the second case requires $Y(t_{2q})\lesssim_n c_{\rm comp}^3$, since $Y(t_{2q})\leq2\vatot({t_{2q}})v$ and $v(t_i-t_{2q})\lesssim_n \vatot({t_{2q}})^2$. Any change of height by $z(t_i)/2$ gives $|\del_t z(t_i)|\gtrsim z(t_i)/(t_i-t_{2q})$ by Step~{\bf 2}. For a decrease the sign follows from $\del_t^2z\geq-C_mt_{2q}^{-m}$. At exit the increase is at least $z(t_i)$. Reaching the fixed height gives a change of at least $2\fsub(\vatot(t_i))/3$, proving~\eqref{eq:entry-ridge-time}. Finally, $(t_i-t_{2q})\vbtot(t_i)\lesssim\vatot(t_i)$ and $\hsub(t_i)\lesssim\fsub(\vatot({t_{2q}}))$ give the second comparison in~\eqref{eq:entry-free-time}. For the last one we use $\vbtot(t_i)\geq\del_t\hcomp(t_i)$ and $\vatot(t_i)\lesssim(1+t_i)/\hsub(t_i)$ from~\eqref{eq:squeezing-global-ridge}.
\end{proof}

\paragraph{Weighted integrability of the dominant potential.}
For $3\leq n\leq9$ we combine the velocity bound from ridge separation with the bound by the average velocity since the initial slice. This gives a power weight in the integral of the dominant potential.

\Needspace{4\baselineskip}
\begin{lemma}[Weighted integrability of the dominant potential]\label{prop:weighted-integrability-rolling}
Under the assumptions of~\autoref{prop:basic-bounds-integrable}, fix $V\in\Chamberred(w)$ with $V_{\mathrm{tot}}=\sum_i V^i=1$. For every $p>0$ and every normal flow line present on $[\underline t,\overline t]$, one has
\bel{eq:weighted-squeezing-power}
 \int_{\underline t}^{\overline t} \Ucal_{\dom}(s,x) G(-V,\vb(s,x))^{p-1} \,ds
 \lesssim_n \frac{1}{p} \big(G(-V,\vb(\underline t,x))^p-G(-V,\vb(\overline t,x))^p\big).
\ee
For $3\leq n\leq9$, under the hypotheses of both items of~\autoref{lem:global-ridge-squeezing}, one also has, for $0<p<1$, the estimate
\bel{eq:ridge-weight-integral}
 \int_{\underline t}^{\overline t}\fsub(\vatot(s))^{1-p}\Ucal_{\dom}(s)\,ds
 \lesssim_p \vbtot(\underline t)^p .
\ee
If moreover $\fsub(y)\gtrsim\sqrt y$ for large $y$, then for each $0\leq\theta<1/3$ one has
\bel{eq:frame-power-integral}
 \vbtot(t)\lesssim t^{-1/3},\qquad
 \int_{\underline t}^{\overline t}s^\theta\Ucal_{\dom}(s)\,ds
 \lesssim_\theta{\underline t}^{\theta-1/3}.
\ee
The constants may depend on the initial bounds, $t_0$ and the rates, independently of $\overline t$.
Under the decay assumptions of~\autoref{prop:rolling-rho-decay}, on a line present for all times one also has
\be
 \int_{t_0}^{+ \infty}(\log t)\,\Ucal_{\dom}(t,x) \,dt<+ \infty.
\ee
\end{lemma}
\phantomsection\label{rates:use:5997}
\begin{proof}
We multiply~\eqref{bound-NGVb-corr} by $G(-V,\vb)^{p-1}$ and integrate in billiard time. For $0<p<1$, the upper bound $G(-V,\vb)\lesssim_n\vbtot\lesssim1/\fsub(\vatot)$ in~\eqref{eq:squeezing-global-ridge} gives~\eqref{eq:ridge-weight-integral} by~\eqref{eq:weighted-squeezing-power}. For the time weight, $G(-V,\vb)\asymp_n\vbtot$ by causality and the timelike margin of the reduced chamber. Hence~\eqref{eq:rolling-velocity-comparison} and~\eqref{eq:squeezing-global-ridge} give at late times
\be
 (t-t_0)\vbtot(t)\lesssim\vatot(t)
 \lesssim\vbtot(t)^{-2}.
\ee
This proves the velocity estimate. Taking $p=1-3\theta>0$ in~\eqref{eq:weighted-squeezing-power}, we obtain~\eqref{eq:frame-power-integral} since $G(-V,\vb)^{p-1}\gtrsim t^\theta$. For the logarithmic estimate, the pointwise decay of the brackets gives
\be
 w_A\cdot\va\geq\frac12 \log t - \hstop-C\geq\frac14\log t-C
\ee
at late times, by the bound on $\hstop$ in~\autoref{def:rolling-triple}. The time-weighted potential bound follows from the last assertion in~\autoref{prop:rolling-rho-decay}.
\end{proof}

\subsection{Asymptotic behavior of the velocity and frame}

\paragraph{The limit velocity.}

The distinction between dimensions follows from the causal nature of the chamber. We use $\log\Xi_{\vS}(t)=o(t)$, which follows from~\eqref{eq:rolling-parameter-bounds} since $\log\Xi_{\vS}\leq\hsub/4+\Obig(1)$ and $\hsub=o(t)$.

\begin{proposition}[Limit velocity in the billiard chamber]\label{prop:basic-bounds-vbinfty}
Under the assumptions of~\autoref{prop:rolling-rho-decay}, including~\eqref{eq:triple-bracket-decay}, suppose further that $\sup_t(1+t)^3\Phi_{2,\mathrm{rel}}(t)<+ \infty$ and $\log\Xi_{\vS}(t)=o(t)$. Along a normal flow line present for all times the velocity has a limit $b_\infty$. This limit is either zero or a future null vector in the open billiard chamber. In particular, $b_\infty=0$ if $3\leq n\leq9$. If $b_\infty\neq0$, there exist $a_\infty$ and $c>0$ such that along the given normal flow line one has
\be
 |\vb(t)-b_\infty| +|\va(t)-t b_\infty-a_\infty|\lesssim e^{-ct}, \qquad \text{if } \vb_\infty\neq 0 .
\ee
All wall heights then exceed $2 \hsub(t)/3$ for all sufficiently large $t$. If this is the reference line of the billiard decomposition, the last Kasner epoch has infinite duration.
\end{proposition}
\phantomsection\label{rates:use:6028}
\begin{proof}
Integrability of the potential and the variation estimate give convergence of $\vb$. The constraint gives $G(b_\infty,b_\infty)=0$: along a sequence tending to infinity the integrable nonnegative potential tends to zero, and the relative error is bounded by $\Phi_{2,\mathrm{rel}}\Ucal_{\dom}$. The decay $W_A\to0$ for every wall and $\va(t)/t\to b_\infty$ imply $w_A\cdot b_\infty\geq0$ for every wall.

Assume $b_\infty\neq0$, and partition the walls according as $w_A\cdot b_\infty$ is positive or zero. For every wall of the first kind, $w_A\cdot\va(t)=t(w_A\cdot b_\infty)+o(t)$; the bound $|C_A|\lesssim_n\Xi_{\vS}$ and subexponential growth imply exponential decay of its weighted potential. The walls of the second kind contribute nothing to the contraction of the dominant velocity equation with $b_\infty$. Contract the velocity equation with $b_\infty$ and integrate towards infinity. Since $G(b_\infty,b_\infty)=0$, we obtain
\be
 0\leq-G(b_\infty,\vb(t))\lesssim e^{-ct}+ \int_t^{+ \infty} \Phi_{2,\mathrm{rel}}(s)\Ucal_{\dom}(s) \, ds\lesssim(1+t)^{-3}.
\ee
For a fixed nonzero future null vector $b_\infty$ and bounded future causal $\vb$, we have $-G(\vb,\vb)\lesssim-G(b_\infty,\vb)$ (we resolve $\vb$ along $b_\infty$, a second future null direction and their spacelike orthogonal complement). Thus $\Ucal_{\dom} \lesssim(1+t)^{-3}$ and $|\vb-b_\infty|\lesssim(1+t)^{-2}$. Integrating in billiard time gives $\va- t b_\infty= \Obig(1)$. If a wall had $w_A\cdot b_\infty=0$, its height would be bounded, contradicting $W_A\to0$. Hence the limit lies in the open chamber, which contains no nonzero future null vector when $3\leq n\leq9$ by~\autoref{prop:chamber-future}.

In the nonzero case, all $w_A\cdot b_\infty>0$. Since $\va=t b_\infty+ \Obig(1)$ and $\log\Xi_{\vS}=o(t)$, the dominant potential is exponentially decreasing. By~\autoref{prop:basic-bounds-integrable}, so is $|\vb-b_\infty|$, by integration from $t$ to infinity. Thus $\va-tb_\infty$ converges exponentially to $a_\infty$. Finally $w_A\cdot\va=t(w_A\cdot b_\infty)+ \Obig(1)$ and $\hsub=o(t)$, proving the last assertion.
\end{proof}

\paragraph{Convergence of the frame.}
We use the weighted integrability of the dominant potential to quantify the variation and the asymptotic behavior of the Iwasawa frame.

\Needspace{4\baselineskip}
\begin{proposition}[Variation and convergence of the frame]\label{prop:basic-bounds-frame}
Under the assumptions of~\autoref{prop:basic-bounds-timelike}, for every normal flow line and $\underline t \leq \overline t$ one has
\be
\aligned
 |\ehat^{*i}(\ve_k)(\overline t,x) - \ehat^{*i}(\ve_k)(\underline t,x)|
 \lesssim_n\int_{\underline t}^{\overline t}\Xi_{\ve}(s)\big(e^{\hstop}\Ucal_{\dom}+\Xi_{\vS}e^{-2\hsub}\big)(s,x)\,ds.
\endaligned
\ee
On a normal line present for all times under the hypotheses of~\autoref{prop:basic-bounds-integrable}, the frame and coframe converge to mutually dual bases in either of the following cases.
\bei
\item $3\leq n\leq9$, both parts of~\autoref{lem:global-ridge-squeezing} apply and $\fsub(y)\gtrsim\sqrt y$ at infinity.
\item The decay assumptions of~\autoref{prop:rolling-rho-decay} hold and $e^{\hstop(t)}\lesssim \log t$.
\eei
\end{proposition}
In the first case, the gap between $1/4$ and $1/3$ allows the power weight in~\eqref{eq:frame-power-integral}. With only logarithmic integrability we use the last bound in~\eqref{eq:long-time-rate-bounds} instead.
\phantomsection\label{rates:use:6060}

\begin{proof}
\bse
The exact frame evolution in~\eqref{second-evol} and the triangular form of the reference components give
\bel{eq:rolling-frame-columns}
 \del_t(\ehat^{*i}(\ve_k))= \sum_{j =i}^{k-1} \wt{j}{k} \vS_j{}^k\ehat^{*i}(\ve_j),
 \qquad i<k .
\ee
If the coefficient of wall $k$ has the prescribed lower bound, its contribution is bounded by
\be
 \wt{k-1}{k}|\vS_{k-1}{}^k|
 = 2|C_k|^{-1}(C_k^2e^{-2w_k\cdot\va})\leq2e^{\hstop} \Ucal_{\dom}.
\ee
Otherwise the rolling conditions force $w_k\cdot\va\geq\fsub(\vatot)\geq\hsub$, and that contribution is bounded by $\Xi_{\vS}e^{-2 \hsub}$. For $j\leq k-2$, the symmetry bracket is a product of distinct dominant brackets; the ridge condition gives $\wt{j}{k} \leq e^{-2(k-j)\hsub}$ by~\autoref{lem:bound-product-bracket} below. The zero-order rolling bounds on the frame now yield the desired difference estimate. To prove convergence, we use~\eqref{eq:rolling-frame-columns} column by column. In the first case,~\eqref{eq:frame-power-integral} with $\theta=1/4$ gives
\be
 \int_t^\infty e^{\hstop(s)}\Ucal_{\dom}(s)\,ds\lesssim(1+t)^{-1/12}.
\ee
In the second case the logarithmic integral of~\autoref{prop:weighted-integrability-rolling} suffices. In both cases $\Xi_{\vS}e^{-2\hsub}\lesssim e^{-7\hsub/4}$ is integrable by~\eqref{eq:rolling-parameter-bounds} and~\eqref{hsub-is-big}. Thus every scalar coefficient $\wt{j}{k}\vS_j{}^k$ is integrable. The first column is fixed. If the preceding columns converge, they are bounded, so the derivative of the next column is integrable. The limit is unit triangular. Indeed, if $P^i_j\coloneqq \ehat^{*i}(\ve_j)$, then $\del_t P=PA$, where $A_{ij}\coloneqq e^{-2(\va^j-\va^i)}\vS_i{}^j$ for $i<j$ and the other entries vanish. Since $P^{-1}$ is polynomial in the entries of $P$, it converges to $P_\infty^{-1}$ and $\del_t P^{-1}=-AP^{-1}$ is integrable as well.
\ese
\end{proof}

\paragraph{Compatibility of the pointwise rates.}

For either standard triple of~\autoref{def:standard-rolling-triples}, the polynomial bounds of~\autoref{lem:standard-rolling-triples} give $(1+t)^m\Phi_{2,\mathrm{rel}}(t)\to0$ for every $m>0$ by~\eqref{eq:relative-wall-factor}. The same holds for the discarded terms in~\eqref{equa-err-fc}. Indeed, $\hsub$ grows like $(2+t)^{1/6}$ in the first family and dominates $(2+t)^\eta$ for every $\eta<1/2$ in the second. Both choices satisfy the growth requirements on $\hsub$ and $\fsub$ in~\autoref{prop:finite-passage}, since $\fsub(y)\gtrsim\sqrt y$ for large $y$. The entrance estimate of~\autoref{prop:moving-entrance} uses~\eqref{eq:triple-entrance}, which requires $2\alpha\geq\beta$ with the compression in~\eqref{eq:rates-logarithmic} and holds for all the choices in~\eqref{eq:common-switching}. The comparison with $\mu_\diamond$ in~\autoref{prop:rolling-impulse} requires a separate estimate.

\section{Generalized Kasner geometry and observer fate}
\label{sec:fate}

\subsection{Kasner epochs and generalized Kasner metrics}

\paragraph{Kasner metric in \STabLe\ variables.}
We compare the geometry of a pointed rolling development with generalized Kasner metrics on a Kasner epoch and across successive symmetry bounces (\autoref{prop:rolling-Kasner-approx} and~\autoref{prop:Kasner-symmetry-era} below). We then use the Kretschmann scalar to prove future inextendibility in~\autoref{thm:rolling-inextendibility} below. We characterize the occurrence of infinitely many gravitational bounces in~\autoref{cor---inf-grav-boun} below. We begin with the exact Kasner metric.

\begin{definition}
A \niceword{Kasner metric} with exponents $p_1,\dots,p_n$ is the metric on $(- \infty,0) \times\RR^n$ given by
\be
  g_{\Kasner}^{(n+1)} \coloneqq - d\underline{t}^2 + \sum_{1\leq i\leq n} |\underline{t}|^{2p_i} (dx^i)^2,
\qquad \sum_i p_i= \sum_i p_i^2=1.
\ee
\end{definition}

We first express the Kasner metric in our \STabLe\ variables. In the standard Kasner frame, all shear and torsion scalars vanish. To represent Kasner data in the blending regime, we will choose instead a reference frame with nonzero dominant wall coefficients.

\begin{lemma}[Kasner data in the coordinate frame]\label{prop:Kasner-stable}
Consider the reference frame $\ehat_i=\zeta_i\del_i$ with nonzero constants $\zeta_i$. The associated \STabLe\ variables for the Kasner metric are
\be
\vS_i{}^j = \vT^i{}_{jk} =0,
\quad \va^i = \vbtot p_i t- \log|\zeta_i|,
\quad \vb^i=p_i \, \vbtot,
\quad\vL= \vbtot e^{-t \vbtot},
 \quad \ve_i= \ehat_i,
\ee
where $\vbtot=\prod_i|\zeta_i|$ and $t=-\vbtot^{-1}\log|\underline{t}|$. The Hamiltonian constraint gives $G(\vb,\vb)=0$.
\end{lemma}

\begin{proof}
In the reference frame, the metric is diagonal with entries $\zeta_i^2|\underline t|^{2p_i}$. The volume ratio is $|\underline t|\prod_i|\zeta_i|$, since $\sum_i p_i=1$. The chosen time variable makes the lapse equal to this ratio. The formulas for $\va,\vb$ then follow from \eqref{STab-expr}; the shear and torsion vanish and the Hamiltonian constraint follows from $\sum_i p_i^2=1$.
\end{proof}

We now choose a reference frame in which the coefficients of all dominant walls are nonzero, without modifying the Kasner initial data.

\begin{proposition}[Kasner data sets in the blending regime]\label{prop-Kasner-blend}
Let $n\geq3$ and let $\Omega$ be a bounded coordinate domain in a \emph{Kasner time slice} of constant time $\underline{t}$. For any prescribed $\deltabl\in(0,1)$, every Kasner data set admits a reference frame for which the corresponding \STabLe\ data satisfy the following blending conditions, for some $\gammabl\in(0,1)$, uniformly on $\overline\Omega$:
\be
\aligned
  \max_{i,j,k}(|\vS_i{}^j|,|\vT^i{}_{jk}|),\ \max_{i,j}(|\ehat^{*i}(\ve_j)|,|\ve^{*i}(\ehat_j)|)& \leq \gammabl^{-1},\\
 C_A& \geq\gammabl,\qquad A\in\Acal,\\
 e^{-2w_A\cdot\va} & \leq\deltabl^2,\qquad A\in\Acal,
 \\
  \max_i|\vb^i|& \leq\deltabl.
\endaligned
\ee
\end{proposition}

This construction concerns a single time slice: the reference frame is chosen freely while the geometric data are kept fixed. Thus, on the coordinate domain under consideration, a Kasner data set itself belongs to the class of geometric data admitting a representation in the blending regime. It belongs, in particular, to the closure of this class in any Sobolev or Gevrey topology containing these data. This gives no approximation by vacuum data without Killing initial data. To see why they do not imply rolling for all future times when $3\leq n\leq9$, let $\tau$ be the remaining proper time in the exact Kasner metric and $\tau_0=|\underline t|$ its initial value. In the transported coordinates the spatial volume density is proportional to $\tau$ since $\sum_i p_i=1$. The determinant of the reference frame constructed below is constant in space. In the billiard gauge we therefore have
\be
 e^{-\vatot}=d\,\tau/\tau_0,\qquad
 \del_t\tau=-d\,\tau/\tau_0,\qquad
 \vbtot=d/\tau_0>0 ,
\ee
where $d$ is the initial lapse. This contradicts~\eqref{eq:squeezing-global-ridge} on any infinite line satisfying its hypotheses, since $\hsub\to\infty$. The contradiction does not identify which rolling condition fails first. In particular it gives no finite time at which the dominant torsion vanishes.

\begin{proof} We keep the geometric data $(g_0,\vK_0)$ unchanged.

\noindent{\bf 1. \it Choice of a coframe with non-vanishing shear scalars.}
On the selected Kasner time slice, we choose linear spatial coordinates $y^i$ such that
\be
 g_0= \sum_i(dy^i)^2, \qquad \vK_0= \sum_i k_i(dy^i)^2, \qquad k_i=p_i/|\underline t|.
\ee
Since $\sum_i p_i= \sum_i p_i^2=1$, the matrix $K_0= \operatorname{diag}(k_1,\dots,k_n)$ is not a multiple of the identity. For each $1\leq i<n$, the (analytic) function $Q\mapsto(Q^TK_0Q)_{i,i+1}$ on $SO(n)$ is not identically zero, as is seen by choosing two eigenvectors with distinct eigenvalues and rotating them by an angle $\pi/4$ into the corresponding directions.
Thus, by analyticity, a generic rotation, arbitrarily close to the identity, yields a constant orthonormal coframe denoted by $(\sigma^i)$ in which all adjacent off-diagonal components of $\vK_0$ are nonzero, with $\sigma^i= \sum_j Q^j{}_i\,dy^j$.

\bse
\vskip.2cm
\noindent{\bf 2. \it Choice of a coframe with non-vanishing torsion.}
Let $\phi$ be a linear function satisfying $d\phi= \kappa\sigma^1$ for some $\kappa>0$, and set
\be
 v= \cos\phi\,\sigma^{n-1}+ \sin\phi\,\sigma^n, \qquad
 v_\perp=- \sin\phi\,\sigma^{n-1}+ \cos\phi\,\sigma^n.
\ee
For a small nonzero angle $\beta$, we perform a rotation in the $(\sigma^1,v)$ plane, namely
\be
 Y^{*1}= \cos\beta\,\sigma^1+ \sin\beta\,v, \qquad
 \widetilde v=- \sin\beta\,\sigma^1+ \cos\beta\,v,
\ee
and set
\be
 Y^{*(n-1)}= \cos\phi\,\widetilde v- \sin\phi\,v_\perp, \qquad
 Y^{*n}= \sin\phi\,\widetilde v+ \cos\phi\,v_\perp,
\ee
leaving the other coframe elements unchanged. The resulting orthonormal coframe $(Y^{*i})$ is uniformly close to $(\sigma^i)$ for $\beta$ sufficiently small, so that all adjacent off-diagonal components of $\vK_0$ remain nonzero. On the other hand, a direct calculation yields
\be
 dY^{*1}= \kappa\sin\beta\,\sigma^1\wedge v_\perp, \qquad
 Y^{*1}([Y_{n-1},Y_n])=-dY^{*1}(Y_{n-1},Y_n)= \kappa\sin^2 \beta,
\ee
where $(Y_i)$ is the dual frame. Thus the commutator component associated with the gravitational wall is also nonzero.
\ese

\bse
\vskip.2cm
\noindent{\bf 3. \it Rescaling of the reference frame.}
For some $L>0$ to be chosen, we set $\alpha_i=iL$, $d_i=e^{- \alpha_i}$, and $d= \prod_i d_i$, and introduce the reference frame $\ehat_i=d_iY_i$. Since this frame is already $g_0$-orthogonal, we have $\ve_i= \ehat_i$. The formulas \eqref{STab-expr} and \eqref{gK-expr} yield
\be
 \va^i= \alpha_i, \qquad \vb^i=d\vK_0(Y_i,Y_i), \qquad
 \vS_i{}^j = 2d\frac{d_i}{d_j} \vK_0(Y_i,Y_j)\quad(i<j),
\ee
together with
\be
 \vT^1{}_{(n-1)n}= \frac{d_{n-1}d_n}{d_1} \kappa\sin^2 \beta.
\ee
The volume factor is $d$, so that the lapse in~\eqref{billiard-time-gauge} is the constant $\vL=d$.

Since $w_A\cdot\va=L$ for $A\geq2$ and $w_1\cdot\va\geq2L$, we choose $L$ sufficiently large so that all dominant wall brackets and all velocity components satisfy the expected upper bounds. Once $\beta$ and $L$ are fixed, the relevant shear and torsion scalars are bounded away from zero uniformly on $\overline\Omega$, and all frame, shear, and torsion components are bounded. By changing the signs of the reference frame vectors, if needed, we make all dominant coefficients positive: the successive relative signs fix the adjacent shears, and a simultaneous change of all signs fixes the sign of the gravitational coefficient. Choosing $\gammabl$ sufficiently small gives the desired inequalities.
\ese
\end{proof}

\paragraph{Generalized Kasner geometry.}

The frozen solutions of~\autoref{sec:approximations} retain the spatial dependence of the entrance data. Accordingly, the geometry appropriate to a Kasner epoch of a rolling development \emph{need not be spatially homogeneous.}

\begin{definition}\label{def:generalized-Kasner}
Let $(\omega^i(x))$ be a spatial coframe, independent of $t$, and let $a_0(x),b_0(x)$ be two vector-valued functions with $b_{0,\mathrm{tot}}(x)>0$ and $G(b_0(x),b_0(x))=0$. One calls
\be
 a(t,x)=a_0(x)+(t-t_{\rm in})b_0(x),\qquad g_{\rm fro}^{(n+1)} =-e^{-2 \sum_i a^i(t,x)}dt^2 + \sum_i e^{-2a^i(t,x)} \omega^i(x)\otimes\omega^i(x)
\ee
a \niceword{generalized Kasner metric}. The Kasner exponents are the functions
\be
 p_i(x)=b_0^i(x)/b_{0,\mathrm{tot}}(x),\qquad \sum_i p_i(x)= \sum_i p_i(x)^2=1 .
\ee
\end{definition}

We keep the billiard time $t$ in this metric, with lapse $e^{-\sum_i a^i}$ relative to the prescribed coframe and zero shift. Along each fixed spatial line the remaining proper time is $e^{-\sum_i a^i(t,x)}/b_{0,\mathrm{tot}}(x)$. The scale factors are powers of this quantity, with exponents $p_i(x)$. If $a_0,b_0$ are constant and the coframe is closed, the metric is locally a classical Kasner metric. In general the spatial derivatives of the data and the commutators of the dual frame need not vanish, and the generalized Kasner metric is not necessarily a vacuum solution.

\begin{definition}\label{def:Kasner-domain}
Given a Lorentzian manifold $(\Mcal^{(n+1)},g^{(n+1)})$, an open subset $U$ is a \niceword{pointwise approximate generalized Kasner domain} with accuracy $\varepsilon$ if there exists a diffeomorphism onto a domain equipped with a generalized Kasner metric such that the components of the difference of the two metrics in the reference orthonormal frame are bounded by $\varepsilon$. If the reference metric is classical Kasner, one calls $U$ a \niceword{pointwise approximate Kasner domain}.
\end{definition}

Consider a Kasner epoch $[t_{2q},t_{2q+1}]$. At each spatial point write $b(x)= \vb(t_{2q},x)$. If $b_{\mathrm{tot}}>0$ and $|G(b,b)|\ll b_{\mathrm{tot}}^2$, the Euclidean nearest-point projection of $b/b_{\mathrm{tot}}$ onto the Kasner sphere, centered at $(1/n,\dots,1/n)$ in the hyperplane $\sum_i p_i=1$, is given by
\bel{equa-formK}
 p_i= \frac1n+ \sqrt{1-1/n} \,\frac{b^i/b_{\mathrm{tot}}-1/n}{|b/b_{\mathrm{tot}}-(1/n,\dots,1/n)|}.
\ee
Taking $b_0=b_{\mathrm{tot}}p$, we obtain a future null velocity with $|b-b_0|\lesssim_n |G(b,b)|/b_{\mathrm{tot}}$. The latter estimate follows by subtracting the two radii in the hyperplane. This projection can be performed at each spatial point.

\paragraph{Approximation during a Kasner epoch.}

We use the affine approximation of~\autoref{prop:far-wall} and compare the spacetime metric with the generalized Kasner geometry determined by the entrance data.

\Needspace{4\baselineskip}
\begin{proposition}[Generalized Kasner approximation on a Kasner epoch]\label{prop:rolling-Kasner-approx}
Consider a Kasner epoch $[t_{2q},t_{2q+1}]$ under the assumptions of~\autoref{prop:far-wall} and a generalized Kasner metric $g_{\rm fro}^{(n+1)}$ as in~\autoref{def:generalized-Kasner}, with $t_{\rm in}=t_{2q}$. Write $\ve^{*i}= \sum_j M^i{}_j\omega^j$ and introduce the exponent and coframe errors
\bel{equa-theta-lambda}
 \eta(t,x)\coloneqq\max_i|\va^i(t,x)-a^i(t,x)|,\qquad
 \theta(t,x)\coloneqq\max_{i,j}|\exp\bigl(a^j-a^i\bigr)(M^i{}_j-\delta^i_j)|.
\ee
\bei

\item Provided $\eta,\theta\leq1$, the difference between the two spacetime metrics, expressed in the reference orthonormal frame, satisfies
\be
 \max_{0\leq\mu,\nu\leq n}|(g^{(n+1)}-g_{\rm fro}^{(n+1)})_{\mu\nu}|
 \lesssim_n \eta+ \theta.
\ee
Furthermore, the exponent error satisfies
\be
 \eta(t,x)\lesssim_{n,\Xi_{\ve}} |\va(t_{2q},x)-a_0(x)|+ \int_{t_{2q}}^t(t-s)\Phi_2(s) \,ds+(t-t_{2q})|\vb(t_{2q},x)-b_0(x)|.
\ee
In particular, with $a_0(x)= \va(t_{2q},x)$ and $\omega^i(x)= \ve^{*i}(t_{2q},x)$, the initial exponent and coframe errors vanish and
\be
 \theta(t,x)\lesssim_n \exp\bigl(\max_{i,j}(a^j-a^i)(t,x)\bigr)\Xi_{\ve}(t)\int_{t_{2q}}^t\Xi_{\ve}(s)\Phi_1(s)\,ds .
\ee

\item The remaining initial velocity error is estimated by the projection above whenever its hypotheses hold. Under the hypotheses of~\autoref{prop:basic-bounds-lower-velocity-rolling}, the relative error estimate~\eqref{eq:relative-wall-remainders} gives at the entrance to a nonempty Kasner epoch
\be
 \frac{|G(\vb,\vb)|}{\vbtot^2}(t_{2q},x)\lesssim (1+t_{2q})^2 \Xi_{\vS}(t_{2q})^2e^{-\hsub(t_{2q})/2}.
\ee
Indeed, at the entrance to a nonempty Kasner epoch, $\Ucal_{\dom} \lesssim_n\Xi_{\vS}^2e^{-\hsub/2}$ by~\autoref{lem:rolling-wall-separation}, while $\vbtot\gtrsim (1+t)^{-1}$ by~\autoref{prop:basic-bounds-lower-velocity-rolling}. The constant in the latter bound depends on the initial velocity of the normal flow line. Thus the null projection is defined at sufficiently late entrances on such a line whenever $(1+t)^2\Xi_{\vS}(t)^2e^{-\hsub(t)/2}\to0$, in particular under the rates for future inextendibility~\eqref{eq:ibis-time-rate} and~\eqref{eq:inext-admissible-rates}. For the entrance coframe the factor $\exp\bigl(\max_{i,j}(a^j-a^i)\bigr)$ can be large even when the frame changes very little.

\item \emph{Choice of a time-independent coframe.}
For the same affine reference exponents one can choose a single spatial coframe on the entrance ball such that, if $\eta\leq1$ throughout the epoch, then
\bel{eq:kasner-adapted-coframe}
 \sup_{t,x}\theta(t,x)
 \lesssim_n\sum_{k=1}^{n-1}
 \Bigl(\int_{t_{2q}}^{t_{2q+1}}\Xi_{\vS}(u)e^{-\hsub(u)/4}\,du\Bigr)^k .
\ee
The same estimate holds on any finite interval from the start of the Kasner epoch to any time in that epoch, with the coframe chosen for this shorter interval.
\eei
\end{proposition}

\begin{proof}
\bse
In the reference orthonormal coframe $(e^{-\sum_i a^i}dt,e^{-a^j} \omega^j)$, the time component of the spacetime metric satisfies
\be
 |g^{(n+1)}_{00}+1|=|e^{-2(\vatot-\sum_i a^i)}-1|\lesssim_n\eta.
\ee
The spatial block is $Q^TQ$, where
\be
 Q^i{}_j=e^{-\va^i+a^j}M^i{}_j
 =e^{a^i-\va^i}(\delta^i_j+\exp\bigl(a^j-a^i\bigr)(M^i{}_j-\delta^i_j))
\ee
and it follows that
\be
 \max_{i,j}|Q^i{}_j-\delta^i_j|\lesssim_n\eta+ \theta,\qquad
 \max_{i,j}|(Q^TQ)_{ij}-\delta_{ij}|\lesssim_n\eta+ \theta.
\ee
\ese
On the other hand, the exponent estimate follows directly from~\autoref{prop:far-wall}, applied at the same point~$x$, by subtracting the two affine trajectories with entrance velocities $\vb(t_{2q},x)$ and $b_0(x)$. If $\omega^i(x)= \ve^{*i}(t_{2q},x)$, the change-of-coframe matrix satisfies $M^i{}_j-\delta^i_j= \ve^{*i}(t,x)(\ve_j(t_{2q},x)-\ve_j(t,x))$. Thus the rolling frame bounds and the affine approximation estimate~\eqref{equa-515} give the estimate for the entrance coframe.

\paragraph{Integration from a maximum of each gap.}
Write $d_{ij}=a^j-a^i$ for $i<j$. We use only concavity in time of each $d_{ij}$ and the lower bound $\va^j-\va^i\geq\hsub/4$ from~\autoref{lem:rolling-wall-separation}. The latter follows by adding adjacent symmetry heights. By~\eqref{STab-expr}, the matrix $P$ of the moving frame in the fixed frame satisfies $\del_t P=PA$, where $A$ is strictly upper triangular and
\bse
\be
 A_{ik}=e^{-2(\va^k-\va^i)}\vS_i{}^k,\qquad
 \exp\bigl(d_{ik}\bigr)|A_{ik}|\leq e^{2\eta}\Xi_{\vS}e^{-\hsub/4}\qquad(i<k).
\ee
We seek an upper triangular $M$ with unit diagonal satisfying $\del_t M=-AM$. Then $PM$ is independent of time and its columns have dual coframe $\omega$ with $\ve^{*i}=\sum_j M^i{}_j\omega^j$.

At each spatial point we use only the interval on which it is present. For each pair $i<j$ choose a time $v_{ij}$ where $d_{ij}$ is within one of its maximum on that interval. For an affine gap we can integrate from the entrance if it decreases and from near the last available time if it increases. In increasing order of $j-i$ set
\be
 M^i{}_j(t)=-\int_{v_{ij}}^t\sum_{i<k\leq j} A_{ik}(u)M^k{}_j(u)\,du .
\ee
For $u$ between $v_{ij}$ and $t$, concavity gives $d_{ij}(t)\leq d_{ij}(u)+1$. Since $d_{ij}=d_{ik}+d_{kj}$, with $d_{jj}=0$, we obtain
\be
 \exp\bigl(d_{ij}(t)\bigr)|M^i{}_j(t)|
 \leq e^3\int_{\min(t,v_{ij})}^{\max(t,v_{ij})}
 \Xi_{\vS}(u)e^{-\hsub(u)/4}
 \sum_{i<k\leq j}\exp\bigl(d_{kj}(u)\bigr)|M^k{}_j(u)|\,du .
\ee
\ese
The diagonal contributes one. Induction terminates after at most $n-1$ factors and proves~\eqref{eq:kasner-adapted-coframe}.

We can make the choices locally constant in space. Indeed the last available time, capped by the end of the time interval under consideration, is continuous by strict nesting of the balls: their radii decrease faster than their centers move. At a given point choose the times strictly before that last time, within half a unit of the maximum in value, using the entrance itself for a degenerate interval. The same times work in a neighborhood by continuity, taking the entrance near the lateral boundary of the initial ball. We combine the resulting matrices $M$ by a time-independent partition of unity on the entrance ball. This preserves the equation, the unit diagonal, triangularity and the estimate. In particular no extension of the flow beyond its spatial domain is needed.
\end{proof}

\paragraph{Comparison with a classical Kasner metric.}

We can also freeze the reference data at the spatial point $x_*$ and choose a constant coordinate coframe adapted to the entrance frame there. In that case the reference is the homogeneous Kasner metric. Applying the affine estimate at $x_*$ and the spatial fluctuation estimate at time $t$ gives
\be
 \eta(t,x)\lesssim_{n,\Xi_{\ve}}\Phi_1(t)+ \int_{t_{2q}}^t(t-s)\Phi_2(s) \, ds
 +(t-t_{2q})|\vb(t_{2q},x_*)-b_0|.
\ee
For the coframe, let $C_0$ bound the reference frame, its inverse and their first coordinate derivatives on the chart. The spatial fluctuation estimate at the entrance and the affine approximation estimate~\eqref{equa-515}, with the difference of inverses estimated in terms of the two inverse bounds, yield
\be
 \theta(t,x)\leq C(C_0,n)\Xi_{\ve}(t)\Xi_{\ve}(t_{2q})\exp\bigl(\max_{i,j}(a^j-a^i)(t)\bigr)
 \Bigl( (1+ R_\infty(t_{2q})^{-1}) \,2 r(t_{2q})+ \int_{t_{2q}}^t\Xi_{\ve}(s)\Phi_1(s) \, ds \Bigr).
\ee
Here the spatial estimate is obtained by integration along two radial geodesics at the entrance time; when a minimizing geodesic joining $x$ and $x_*$ stays inside the entrance domain, the factor $2 r(t_{2q})$ can be replaced by $d_{\ehat}(x,x_*)$. This gives a classical Kasner approximation when these additional spatial errors are sufficiently small. Both comparisons are pointwise estimates of the metric itself: they do not give estimates of its spatial derivatives or curvature.

\paragraph{Asymptotic geometry on the last Kasner epoch.}

On a normal flow line present for all times, a nonzero limiting velocity allows us to use the limiting data for the comparison up to infinite time.

\begin{proposition}[Asymptotic Kasner geometry in an open direction]\label{prop:asymptotic-generalized-Kasner}
Under the assumptions of~\autoref{prop:basic-bounds-vbinfty}, consider a normal flow line at $x$ present for all times, on which $b_\infty(x)\neq0$. Denote by $a_\infty(x)$ the limit of $\va(t,x)-t b_\infty(x)$. The frame $\ve_i(t,x)$ converges to a frame $\ve_i^\infty(x)$. Set $a(t,x)=a_\infty(x)+t b_\infty(x)$ and let $(\omega^i(x))$ be the coframe dual to $(\ve_i^\infty(x))$. Extend these data locally in space, for instance by keeping their coordinate components constant. Then, in the orthonormal frame of the resulting generalized Kasner metric of~\autoref{def:generalized-Kasner}, one has
\be
 \max_{0\leq\mu,\nu\leq n}|(g^{(n+1)}-g_{\rm fro}^{(n+1)})_{\mu\nu}|(t,x)\lesssim e^{-ct},
\ee
for some $c>0$ depending on the limiting velocity.
\end{proposition}

In particular, this applies at $x_*$ if the reference trajectory has a nonzero limiting velocity. In a pointed rolling development with shrinking spatial sections, it does not yield limiting data on a fixed open spatial set, or a spatially uniform comparison with a single frozen limiting coframe. The finite-interval estimates above keep their spatial dependence. In~\autoref{sec:high-dimensions} we obtain a uniform comparison on a fixed ball for data near a strictly outgoing Kasner solution.

\begin{proof}
\bse
By~\autoref{prop:basic-bounds-vbinfty}, the exponent error is exponentially decreasing and $b_\infty^j-b_\infty^i>0$ for all $i<j$. We use the exact frame equation~\eqref{second-evol}. In the reference frame $\ehat$, denote the matrix whose columns are the vectors $\ve_i$ by $F$. It satisfies
\be
 \del_t F=F A,\qquad A^i{}_j=e^{-2(\va^j-\va^i)} \vS_i{}^j\quad(i<j),\qquad A^i{}_j=0\quad(i\geq j).
\ee
For any $\varepsilon>0$ and all $i<j$, we have
\be
 |A^i{}_j(s)|\lesssim_\varepsilon e^{-2s(b_\infty^j-b_\infty^i)+ \varepsilon s}.
\ee
It follows that $A$ is integrable, hence the bounded unit triangular matrix $F$ converges to a unit triangular matrix $F_\infty$.

For fixed $t$, consider the matrix with entries $\exp\bigl(a^j(t)-a^i(t)\bigr)(F(t)^{-1}F(s))^i{}_j$ for $s\geq t$. It equals the identity at $s=t$ and its right multiplication coefficient has entries $\exp\bigl(a^j(t)-a^i(t)\bigr)A^i{}_j(s)$. Taking $\varepsilon$ smaller than half the minimum of the positive gaps $b_\infty^j-b_\infty^i$, the preceding bound gives
\be
 \int_t^{+ \infty} \max_{i,j}|\exp\bigl(a^j(t)-a^i(t)\bigr)A^i{}_j(s)|\,ds\lesssim e^{-ct}.
\ee
By integration and Gronwall's inequality, followed by $s\to+ \infty$, we obtain
\be
 \max_{i,j}|\exp\bigl(a^j(t)-a^i(t)\bigr)((F(t)^{-1}F_\infty)^i{}_j-\delta^i_j)|\lesssim e^{-ct}.
\ee
The matrix $F(t)^{-1}F_\infty$ expresses the actual coframe in the limiting coframe. Thus both errors in the algebraic metric comparison of~\autoref{prop:rolling-Kasner-approx} tend to zero exponentially. This proves the desired estimate.
\ese
\end{proof}

\subsection{Kasner geometry during gravitational and symmetry bounces}

\paragraph{Single symmetry bounce.}

The reflection associated with the frozen bounce parameters~\eqref{mu-tau-params} exchanges the two adjacent components of the velocity at each spatial point. The changes in the metric exponents and in the spatial frame \emph{compensate one another}, so that a symmetry bounce \emph{merely changes the representation} of the generalized Kasner metric.

\begin{proposition}[Generalized Kasner geometry across a symmetry bounce]\label{prop-Kasnergeom}
The reference spacetime metric throughout a symmetry bounce is a \emph{single generalized Kasner metric}, provided the reference Hamiltonian constraint holds and the total velocity is positive at each spatial point. The time-independent diagonalization also holds without the constraint, but then the resulting affine velocity need not be null. It is a classical Kasner metric if the entrance data and single-wall parameters are spatially constant in a closed coframe.
\end{proposition}

\begin{proof}
\bse
Consider a symmetry bounce associated with wall $A=j$ and set $i=j-1$ and $X= \mu_\diamond(t- t_\diamond)$. At each spatial point, let $C=C_A^{\rm fro}\ne0$, $\mu=\mu_\diamond>0$, and $t_{\rm in}$ be the entrance time. The sum and difference of the two exponents in the single-wall profile~\eqref{va-vb-single-wall} give $(a^i_{\rm fro}+a^j_{\rm fro})/2=m_0+vt$ and $a^j_{\rm fro}-a^i_{\rm fro}=\log(2|C|/\mu)+ \log\cosh X$. Denote the two entrance coframe elements by $\omega^i_{\rm in},\omega^j_{\rm in}$ and put $u_{\rm in}=w_A\cdot\vb_{\rm fro}(t_{\rm in})$. The exact symmetry-frame profile of~\autoref{prop:rolling-bounce-comparison} gives the time-independent coframe transformation
\be
 \omega^i=e^{-m_0}\sqrt{2|C|/\mu}\big(\omega^i_{\rm in}+ \tfrac{u_{\rm in}}{2C}\omega^j_{\rm in}\big),\qquad \omega^j=e^{-m_0}\operatorname{sgn}(C)\sqrt{\mu/(2|C|)}\,\omega^j_{\rm in}.
\ee
In these one-forms, the reference two-dimensional metric block becomes
\be
e^{-2vt} \Bigl( \cosh X\,(\omega^i- \tanh X\,\omega^j)^2 + \frac{(\omega^j)^2}{\cosh X} \Bigr)
 = \frac{e^{-2vt}}2 \bigl(e^X(\omega^i-\omega^j)^2 +e^{-X}(\omega^i+ \omega^j)^2 \bigr),
\ee
where $v= \vb_\diamond^i= \vb_\diamond^j$ and the one-forms $\omega^i,\omega^j$ and all single-wall parameters may depend on $x$. In the time-independent coframe $(\omega^i-\omega^j,\omega^i+ \omega^j)$, the two metric exponents are affine functions of $t$, with respective velocities
\be
 v- \frac{\mu_\diamond}{2}, \qquad v+ \frac{\mu_\diamond}{2}.
\ee
The other metric velocities remain unchanged, as does the total velocity. The lapse is an exponential with this same total velocity. Time-independent factors in the spatial block can be absorbed in the coframe, choosing the sum of the initial metric exponents to match the initial lapse. The reference Hamiltonian constraint $G(\vb_\diamond,\vb_\diamond)+ \mu_\diamond^2/2=0$ ensures that the resulting velocity is null at each $x$. Thus the metric has the form of~\autoref{def:generalized-Kasner}.
\ese
\end{proof}

\paragraph{Successive symmetry bounces.}

We now use the volume-rescaled Weingarten map to extend~\autoref{prop-Kasnergeom} to the Einstein metric over successive Kasner epochs and symmetry bounces.

\begin{proposition}[Kasner approximation across successive symmetry bounces]\label{prop:Kasner-symmetry-era}
Consider a portion of a pointed rolling development consisting of Kasner epochs and symmetry bounces only, and assume the rolling bounds at order $2$. Let $t_{\rm in}$ denote the entrance time of this portion. In fixed spatial coordinates adapted to the metric at the entrance point $(t_{\rm in},x_*)$, denote by $H(x)$ the matrix of the spatial metric at time $t_{\rm in}$, with $H(x_*)=I$.
Let $(\hache\vK^\sharp)_{\rm fro}$ be the symmetric matrix representing the volume-rescaled Weingarten map of the reference Kasner metric at the entrance time, so that
\be
 \Tr (\hache\vK^\sharp)_{\rm fro}>0, \qquad \Tr\big((\hache\vK^\sharp)_{\rm fro}^2\big)=(\Tr (\hache\vK^\sharp)_{\rm fro})^2.
\ee
Introduce the \emph{initial error}
\be
 \epsilon_0(x)\coloneqq {} |H(x)-I| + \big|H(x)^{1/2}(\hache\vK^\sharp)(t_{\rm in},x)H(x)^{-1/2}-(\hache\vK^\sharp)_{\rm fro}\big| + |\vatot(t_{\rm in},x) - \vatot(t_{\rm in},x_*)|,
\ee
together with the \emph{error accumulated} during the evolution
\be
 \mathcal D(t,x)\coloneqq (1+t-t_{\rm in})\epsilon_0(x)+ \int_{t_{\rm in}}^t(1+t-u)\Phi_{2,0}(u)
 \max_{i,j,k,\,j\neq k}\sup_y\Big(\wtot{j,k}{i},\wtot{i}{}\Big)(u,y) \,du,
\ee
where the supremum is taken over the spatial domain at time $u$.
Then the spacetime metric is well approximated by a \emph{single Kasner metric} $g_{\rm fro}^{(n+1)}$ with spatial metric and lapse given by
\be
 g_{\rm fro}(t)=e^{-2(t- t_{\rm in})(\hache\vK^\sharp)_{\rm fro}}, \qquad
 L_{\rm fro}(t)=e^{- \vatot(t_{\rm in},x_*)-(t- t_{\rm in})\Tr (\hache\vK^\sharp)_{\rm fro}}.
\ee
More precisely, in the reference Kasner orthonormal frame, one has
\be
 \max_{0\leq \mu,\nu\leq n}
 |(g^{(n+1)}-g_{\rm fro}^{(n+1)})_{\mu\nu}|
 \lesssim_{n,\Xi_{\ve}} e^{C_n|(\hache\vK^\sharp)_{\rm fro}|(t- t_{\rm in})} \mathcal D(t,x),
\ee
provided the right-hand side is sufficiently small and the segment $[t_{\rm in},t]\times\{x\}$ lies entirely in the development. Here $\Xi_{\ve}$ in the implied constant denotes its supremum on $[t_{\rm in},t]$. The constant is independent of the number of symmetry bounces.
\end{proposition}
The gain $e^{-\hsub/2}$ on a Kasner epoch is unavailable for the active wall during a symmetry bounce.

At the initial point, the Hamiltonian constraint for the volume-rescaled Weingarten map $\hache\vK^\sharp$ reads
\be
 \hache^2|\vK|_g^2-\vbtot^2=\hache^2 R_g.
\ee
Thus, provided $\vbtot>0$ and $\hache^2|R_g|\ll\vbtot^2$ at the entrance point, we may choose $(\hache\vK^\sharp)_{\rm fro}$ by projecting the eigenvalue vector of $\hache\vK^\sharp$ onto the future null cone with the trace held fixed. The resulting initial matrix error is bounded by $C_n\hache^2|R_g|/\vbtot$ there, by the radial projection estimate above.

The exponential factors entering the definition of $\mathcal D$ are precisely the gravitational and causal propagation brackets. Assume the rolling parameters are admissible (hence \autoref{lem:rolling-wall-separation} applies). The factorization in~\autoref{lem:subdom-brack} shows that these brackets are bounded by $e^{-\hsub/2}$ during Kasner epochs. During symmetry bounces each gravitational or causal propagation bracket contains the inactive gravitational wall factor, or at least one inactive wall factor, and therefore
\be
 \max_{i,j,k,\,j\neq k} \sup_y
 \Big(e^{2(\va^j+ \va^k- \va^i- \vatot)},\
 e^{2(\va^i- \vatot)} \Big)
 \lesssim_n (1+ \sup_{y\in\Mcal_t}\max_A W_A(t,y))^N e^{-5\hsub/2},
\ee
where $N$ depends only on the dimension.

\begin{proof}
\bse
\noindent{\bf 1. \it Evolution of the volume-rescaled Weingarten map.}
In~\eqref{Einstein-evol-ADM}, differentiating $g^{-1}$ cancels the quadratic term in $\vK\circ\vK$ when we raise an index. The identity $\del_t\hache=-\hache\vL\Tr_g\vK$ then cancels the trace term when we differentiate $\hache\vK^\sharp$. In the billiard-time gauge $\vL=\hache$ we obtain
\be
\aligned
  \del_t g&=-2\hache\vK, \qquad
  \del_t\vatot=\vbtot,\\
  \del_t(\hache\vK^\sharp)&=\hache^2\Ric_g^\sharp-\hache(\nabla d\hache)^\sharp.
\endaligned
\ee
We estimate the source in the last equation by using the spatial orthonormal frame $E_i=e^{\va^i} \ve_i$. The components of the normalized commutator $e^{- \vatot}[E_j,E_k]$ in this frame are
\be
 e^{\va^j+ \va^k- \va^i- \vatot} \vT^i{}_{jk}
 + \delta^i_k e^{\va^j- \vatot} \ve_j(\va^k)
 - \delta^i_j e^{\va^k- \vatot} \ve_k(\va^j).
\ee
By the Koszul formula, the normalized connection coefficients $e^{-\vatot}\langle\nabla_{E_j}E_k,E_i\rangle$ are linear combinations of these normalized commutator components. If $Q$ is any such coefficient, an unnormalized derivative of the connection contributes $e^{-2 \vatot}E_l(e^{\vatot}Q)=e^{\va^l-\vatot}(\ve_l Q+ \ve_l(\vatot)Q)$ to the normalized curvature. Differentiation preserves each exponential factor. The quadratic connection terms likewise contain two factors. The normalized Hessian of the lapse is treated in the same manner by writing $\vL^{-1}\nabla d\vL=-\nabla d\vatot+d\vatot\otimes d\vatot$. In view of the rolling bounds at order $2$, we thus obtain
\be
 |\del_t(\hache\vK^\sharp)|_g\lesssim_{n,\Xi_{\ve}} \Phi_{2,0}(t)
 \max_{i,j,k,\,j\neq k} \big(e^{2(\va^j+ \va^k- \va^i- \vatot)},\
 e^{2(\va^i- \vatot)} \big).
\ee
\ese

\bse
\vskip.2cm
\noindent{\bf 2. \it Comparison with the Kasner metric.}
We construct a spatial orthonormal frame $Y$ by solving
\be
  \del_t Y=\hache\vK^\sharp Y, \qquad
 Y(t_{\rm in},x)=H(x)^{-1/2}.
\ee
The evolution equation for $g$ ensures that this frame remains orthonormal. In this frame the symmetric matrix $b=Y^{-1}(\hache\vK^\sharp)Y$ satisfies $\del_t b=Y^{-1}\del_t(\hache\vK^\sharp)Y$. Integrating the preceding estimate yields
\be
 |b(t,x)-(\hache\vK^\sharp)_{\rm fro}|\lesssim_{n,\Xi_{\ve}}\epsilon_0(x)
 + \int_{t_{\rm in}}^{t} \Phi_{2,0}(u)
 \max_{i,j,k,\,j\neq k} \sup_y
 \Big(e^{2(\va^j+ \va^k- \va^i- \vatot)},\
 e^{2(\va^i- \vatot)} \Big)(u,y) \, du.
\ee
\ese

\bse
We compare $Y$ with the reference Kasner frame $Y_0=e^{(t- t_{\rm in})(\hache\vK^\sharp)_{\rm fro}}$. The change-of-frame matrix $W=Y_0^{-1}Y$ satisfies
\be
 \del_t(W-I)=(W-I)(\hache\vK^\sharp)_{\rm fro}-(\hache\vK^\sharp)_{\rm fro}(W-I)
  +W\Big(b-(\hache\vK^\sharp)_{\rm fro}\Big).
\ee
Using the preceding estimate for $b-(\hache\vK^\sharp)_{\rm fro}$ and integrating in time, we obtain
\be
 \int_{t_{\rm in}}^{t}
  \Big|b-(\hache\vK^\sharp)_{\rm fro}\Big|(u,x) \, du
 \lesssim_{n,\Xi_{\ve}}\mathcal D(t,x).
\ee
The spatial metric in the reference Kasner frame is $W^{-T}W^{-1}$. Since $|W(t_{\rm in},x)-I|\lesssim_{n,\Xi_{\ve}}\epsilon_0(x)$, we may apply Gronwall's inequality and invert near the identity. Whenever the right-hand side below is sufficiently small, we obtain
\be
 |W-I|+|W^{-T}W^{-1}-I|\lesssim_{n,\Xi_{\ve}} e^{C_n|(\hache\vK^\sharp)_{\rm fro}|(t-t_{\rm in})}\mathcal D(t,x).
\ee
Finally, integrating the evolution equation for $\vatot$ yields
\be
 \big|\vatot(t,x) - \vatot(t_{\rm in},x_*)-(t- t_{\rm in})\Tr (\hache\vK^\sharp)_{\rm fro}\big|
 \lesssim_{n,\Xi_{\ve}}\mathcal D(t,x).
\ee
Since the lapse is $e^{-\vatot}$, we obtain the same estimate for the time component of the metric in the reference orthonormal frame.
\ese
\end{proof}

\paragraph{Generalized Kasner approximation across symmetry bounces.}

The comparison just established also applies without freezing the entrance data at $x_*$. In an entrance coordinate chart, let $(\hache\vK^\sharp)_{\rm fro}(x)$ be a symmetric matrix field with positive trace and $\Tr\big((\hache\vK^\sharp)_{\rm fro}(x)^2\big)=\big(\Tr(\hache\vK^\sharp)_{\rm fro}(x)\big)^2$. The reference metric and lapse at each $x$ are
\be
 g_{\rm fro}(t,x)=H(x)^{1/2}e^{-2(t-t_{\rm in})(\hache\vK^\sharp)_{\rm fro}(x)}H(x)^{1/2},\qquad L_{\rm fro}(t,x)=e^{-\vatot(t_{\rm in},x)-(t-t_{\rm in})\Tr (\hache\vK^\sharp)_{\rm fro}(x)} .
\ee
Pointwise, this is generalized Kasner geometry, since diagonalizing $(\hache\vK^\sharp)_{\rm fro}(x)$ yields affine exponents with a null velocity. On regions admitting a smooth time-independent eigenframe, the metric has the form of~\autoref{def:generalized-Kasner}. The matrix formula remains meaningful and smooth for smooth entrance data and a smooth matrix field $(\hache\vK^\sharp)_{\rm fro}$, including at eigenvalue multiplicities where the individual eigenvectors need not admit smooth choices.

The conclusion of~\autoref{prop:Kasner-symmetry-era} holds with this reference metric, with $(\hache\vK^\sharp)_{\rm fro}(x)$ in the exponential factor and with the initial error reduced to the second term
\be
 \epsilon_0(x)= \big|H(x)^{1/2}(\hache\vK^\sharp)(t_{\rm in},x)H(x)^{-1/2}-(\hache\vK^\sharp)_{\rm fro}(x)\big|.
\ee
Indeed, the evolution estimate for $b$ in its moving orthonormal frame is unchanged at each fixed $x$. In the comparison argument use $Y_0(t,x)=H(x)^{-1/2}e^{(t-t_{\rm in})(\hache\vK^\sharp)_{\rm fro}(x)}$. Then $W(t_{\rm in},x)=I$, its evolution equation is unchanged, and the lapse comparison starts with zero initial error. No spatial derivative of $(\hache\vK^\sharp)_{\rm fro}(x)$ is used in this estimate.

\paragraph{Single gravitational bounce.}

At a gravitational bounce the reflection acts nontrivially on the Kasner exponents. As before, we identify vectors and linear forms using the Lorentzian metric $G$. The contravariant components of the gravitational wall vector $w_1$ defined in~\eqref{wA-concrete-walls} are
\be
 w_1^i= \delta_1^i- \delta_{n-1}^i- \delta_n^i.
\ee

\begin{lemma}[Gravitational reflection of Kasner exponents]
Given a nonzero future-directed null velocity $b^-$ incident on the gravitational wall ($w_1\cdot b^-<0$), the reflection yields the outgoing velocity
\be
 b^+=b^--(w_1\cdot b^-)w_1, \qquad
 b^+_{\mathrm{tot}}=b^-_{\mathrm{tot}}+w_1\cdot b^-.
\ee
The corresponding Kasner exponents $p_i^\pm=b^{\pm i}/b^\pm_{\mathrm{tot}}$ are related by
\be
 p_i^+= \frac{p_i^--(w_1\cdot p^-)w_1^i}{1+w_1\cdot p^-}.
\ee
This is precisely the BKL transition law~\eqref{intro-Kasner-jump} stated in the introduction, up to a permutation of the indices to reorder the Kasner exponents.
\end{lemma}

\begin{proof}
\bse
The single-wall profile has asymptotic velocities
\be
 b^\pm=b_\diamond\pm\frac{\mu_\diamond}{2}w_1.
\ee
Since $w_1\cdot b_\diamond=0$ and $G(w_1,w_1)= 2$, we have $w_1\cdot b^-=- \mu_\diamond$, hence
\be
 b^+=b^--(w_1\cdot b^-)w_1.
\ee
This reflection preserves the Lorentzian metric $G$ and the future null cone. Since $\sum_i w_1^i=-1$, summing the components yields
\be
 b^+_{\mathrm{tot}}=b^-_{\mathrm{tot}}+w_1\cdot b^-.
\ee
Dividing the reflected velocity by its total component gives the stated formula for the Kasner exponents.
\ese
\end{proof}

\paragraph{Spacetime geometry during a gravitational bounce.}

We next compare the geometry during a gravitational bounce with a reference metric and quantify the transition law~\eqref{intro-Kasner-jump}.

\bei

\item {\bf Reference spacetime metric.}
During the reference gravitational bounce, the spatial frame is kept fixed, while the metric exponents $a_{\rm fro}^i$ evolve according to the single-wall profile given above \eqref{mu-tau-params}. Denoting by $(\omega^i(x))$ the spatial coframe at the entrance time, we obtain the reference spacetime metric
\be
 g_{\rm fro}^{(n+1)}=-e^{-2 \sum_i a_{\rm fro}^i} \,dt^2
 + \sum_i e^{-2a_{\rm fro}^i} \omega^i\otimes\omega^i.
\ee
As for the generalized Kasner metric, the reference coframe need not be closed, but the metric exponents are no longer affine functions of time. The torsion component associated with the gravitational wall plays an essential role in the geometry of the bounce.

\item {\bf Bianchi II geometry.}
For spatially homogeneous single-wall parameters obeying the reference Hamiltonian constraint, a particular choice of coframe yields a reference vacuum metric. Namely, we set
\be
 \omega^1=dy^1-2C_1^0 y^{n-1}dy^n, \qquad
 \omega^i=dy^i\quad(i\neq1).
\ee
For the dual frame $(Y_i)$, the only nonzero commutator, up to antisymmetry, is
\be
 [Y_{n-1},Y_n]= 2C_1^0Y_1.
\ee
Setting $a=a_{\rm fro}$, we introduce the orthonormal frame $E_i=e^{a^i}Y_i$, whose commutator is
\be
 [E_{n-1},E_n]=cE_1, \qquad
 c= 2C_1^0e^{a^{n-1}+a^n-a^1}.
\ee
The Koszul formula gives the sectional curvatures
\be
\operatorname{Sec}(E_{n-1},E_n)=-3c^2/4,\qquad \operatorname{Sec}(E_1,E_{n-1})
 = \operatorname{Sec}(E_1,E_n)=c^2/4,
\ee
while the other coordinate-plane sectional curvatures vanish. In particular, the spatial Ricci tensor is diagonal in this frame and its only nonzero components are
\be
 \Ric_{11}=c^2/2, \qquad
 \Ric_{n-1,n-1}= \Ric_{nn}=-c^2/2.
\ee
The momentum constraint is automatically satisfied, since the second fundamental form is spatially homogeneous and diagonal in this frame and the nonzero commutator involves three distinct indices. On the other hand, the evolution equation for the volume-rescaled Weingarten map and the Hamiltonian constraint give the following two equations in this order
\be
 \del_t b= 2(C_1^0)^2e^{-2w_1\cdot a}w_1, \qquad
 G(b,b)+2(C_1^0)^2e^{-2w_1\cdot a}=0.
\ee
We thus recover precisely the single-wall dynamics associated with the gravitational wall. The corresponding spacetime metric is a Bianchi II vacuum metric, with additional commuting spatial directions when $n>3$.

\item {\bf Approximation of the Einstein metric and transition of Kasner exponents.}
For a general coframe $(\omega^i)$ at the entrance time, the reference metric introduced above need not itself satisfy the vacuum Einstein equation. Nevertheless, the algebraic metric comparison in~\autoref{prop:rolling-Kasner-approx} applies with the single-wall exponents $a_{\rm fro}(t,x)$ in place of the affine exponents.
For a gravitational bounce the same coframe construction applies to the single-wall exponents. Indeed
\bel{eq:gravitational-gap-concavity}
 \del_t^2(a_{\rm fro}^j-a_{\rm fro}^i)
 =2(C_1^0)^2e^{-2w_1\cdot a_{\rm fro}}(w_1^j-w_1^i)\leq0
 \qquad(i<j),
\ee
since the components of the gravitational wall vector are nonincreasing. All symmetry heights are inactive by~\autoref{lem:rolling-wall-separation}. Thus~\eqref{eq:kasner-adapted-coframe} holds with the bounce endpoints whenever the exponent error is at most one. Only the comparison coframe changes. The single-wall parameters still come from the actual entrance data.
We use~\autoref{prop:rolling-bounce-comparison} for the metric exponents, the frame and the lapse. At each $x\in\Mcal_{t_{2q+2}}$ the switching times are those of $x_*$. We therefore retain the actual normal velocities $u=w_1\cdot\vb$ at both ends. With all quantities evaluated at $x$, we set
\be
 \epsilon_{\rm refl}\coloneqq
 \int_{t_{2q+1}}^{t_{2q+2}}e^{-2\hsub(s)}\Phi_2(s)\,ds
 +(\mu+u)(t_{2q+1})+(\mu-u)(t_{2q+2}).
\ee
The last two terms measure the errors in matching to the incoming and outgoing localized velocities. Since $\vb^+=R_1\vb^-$, integrating the bound on $\del_t\vb^+$ in~\autoref{prop:local-trajectories} with~\eqref{equa-err-fc} gives $|\vb(t_{2q+2})-R_1\vb(t_{2q+1})|\lesssim_n\epsilon_{\rm refl}$ without a sign assumption at $x$. Let $b^-$ be a future-directed null approximation to the incoming velocity, with $b^-_{\rm tot}>0$.
Since the Lorentzian reflection $R_1$ associated with the gravitational wall preserves the future null cone, we have
\be
 (R_1b^-)_{\mathrm{tot}} \gtrsim_n b^-_{\mathrm{tot}}.
\ee
Consequently, provided
\be
 \epsilon_{\rm refl}+|\vb(t_{2q+1},x)-b^-|
 \ll b^-_{\mathrm{tot}},
\ee
the outgoing normalized velocity satisfies
\be
 \Bigl|\frac{\vb(t_{2q+2},x)}{\vbtot(t_{2q+2},x)}
 - \frac{R_1b^-}{(R_1b^-)_{\mathrm{tot}}} \Bigr|
 \lesssim_n\frac{\epsilon_{\rm refl}
 +|\vb(t_{2q+1},x)-b^-|}{b^-_{\mathrm{tot}}}.
\ee
Indeed, the reflection estimate controls both the outgoing velocity and its total component, and the preceding lower bound allows us to normalize these velocities.
\eei

\subsection{Future inextendibility}

\paragraph{The Kretschmann scalar in the rolling regime.}

For a Lorentzian metric~$g^{(n+1)}$, the \niceword{Kretschmann scalar} at a spacetime point is the curvature invariant
\be
  \operatorname{\mathbf{Kre}}(g^{(n+1)})
  \coloneqq |\Riem^{(n+1)}|_{g^{(n+1)}}^2
  = \Riem^{(n+1)}_{\mu\nu\rho\sigma} \Riem_{(n+1)}^{\mu\nu\rho\sigma},
\ee
with implied summation over spacetime and abstract Penrose indices raised/lowered using~$g^{(n+1)}$. This contraction is not necessarily nonnegative for a Lorentzian metric.

\begin{proposition}[The Kretschmann scalar in the Kasner and rolling regimes]\label{prop--roll-curv}
\leavevmode
\bei
\item For the Kasner metric one has
\bel{Kre-poly}
 \operatorname{\mathbf{Kre}}(g_{\Kasner}^{(n+1)}) =e^{4\vatot}P_{\operatorname{\mathbf{Kre}}}(\vb),\qquad P_{\operatorname{\mathbf{Kre}}}(b) \coloneqq 2 \sum_{i\neq j}(b^i)^2(b^j)^2 +4\sum_i(b^i)^2(b_{\rm tot}-b^i)^2.
\ee
The polynomial is nonnegative and vanishes precisely when \emph{at most one component of $b$ is nonzero.}
\item For a vacuum \STabLe\ flow in the rolling regime at order $2$, let $\beta=(\beta^i)$ denote the eigenvalues of $\hache\vK^\sharp$ at a spacetime point.
At that point, for some integer $N$ depending only on $n$, one has
\be
 \big|e^{-4\vatot}\operatorname{\mathbf{Kre}}(g^{(n+1)})-P_{\operatorname{\mathbf{Kre}}}(\beta)\big|
 \lesssim_{n,\Xi_{\ve}}\Phi_{2,0}^2(1+\max_A W_A)^N
 \max_{i,j,k,\ j\neq k}\big(\wtot{j,k}{i},\wtot{i}{}\big).
\ee
On a Kasner epoch, by \autoref{lem:rolling-wall-separation}, one has in particular
\be
 \bigl|e^{-4\vatot} \operatorname{\mathbf{Kre}}(g^{(n+1)})-P_{\operatorname{\mathbf{Kre}}}(\vb)\bigr|
 \lesssim_{n,\Xi_{\ve}} \Phi_{2,0}(t)^2e^{- \hsub/2}.
\ee
\eei
\end{proposition}

\begin{proof}
\bse
\noindent{\bf 1. \it Gauss--Codazzi identities.}
We work in the spacetime orthonormal frame consisting of $E_0= \vL^{-1} \del_t$ and $E_i=e^{\va^i} \ve_i$. Denote by $R_{ijkl}$, $R_{ij}$ and $K_{ij}$ the components of the spatial Riemann tensor, the Ricci tensor and the second fundamental form \emph{in this orthonormal spatial frame}. The vacuum Gauss--Codazzi equations and the contraction of the Gauss equation give
\be
\aligned
 \Riem^{(n+1)}_{ijkl} &=R_{ijkl}+K_{ik}K_{jl}-K_{il}K_{jk},\\
 \Riem^{(n+1)}_{0jkl} &=(\nabla_k K)_{jl}-(\nabla_l K)_{jk},\\
 \Riem^{(n+1)}_{0j0l} &=R_{jl}+(\Tr_g K)K_{jl}- \sum_k K_{jk}K_{kl},
\endaligned
\ee
and consequently we obtain
\be
\operatorname{\mathbf{Kre}}(g^{(n+1)})
= \sum_{i,j,k,l}(\Riem^{(n+1)}_{ijkl})^2
 -4\sum_{j,k,l}(\Riem^{(n+1)}_{0jkl})^2
 +4\sum_{j,l}(\Riem^{(n+1)}_{0j0l})^2.
\ee
For the Kasner metric the spatial curvature and the mixed components vanish, and $\hache\vK^\sharp$ is diagonal with entries $\vb^i$. A direct substitution gives~\eqref{Kre-poly}. Its vanishing is equivalent to $b^ib^j =0$ for all $i\neq j$, which also makes the second sum vanish. For a nonzero null velocity these are precisely the flat Kasner metrics.
\ese

\bse
\vskip.2cm
\noindent{\bf 2. \it Curvature estimates in \STabLe\ variables.}
In this proof, abbreviate the pointwise maxima by
\be
 M\coloneqq\max_A W_A,\qquad \mathcal W\coloneqq\max_{i,j,k,\ j\neq k}\Big(\wtot{j,k}{i},\wtot{i}{}\Big).
\ee
As in the proof of \autoref{prop:Kasner-symmetry-era}, the normalized spatial connection coefficients have size $\Obig_{n,\Xi_{\ve}}(\Phi_{1,0} \sqrt{\mathcal W})$ and the normalized spatial curvature has size $\Obig_{n,\Xi_{\ve}}(\Phi_{2,0} \mathcal W)$. In the orthonormal frame $(E_i)$ the diagonal entries of $\hache\vK^\sharp$ are $\vb^i$. For the off-diagonal entries we have
\be
 \hache\vK(E_i,E_j)= \frac12e^{\va^i- \va^j} \vS_i{}^j, \qquad i<j.
\ee
Each normalized spatial derivative $e^{- \vatot}E_i=e^{\va^i- \vatot} \ve_i$ introduces the square root of a causal propagation bracket.
By the product rule, $\hache^2\nabla\vK$ in this frame consists of normalized derivatives of $\hache\vK$, terms $e^{\va^i-\vatot}\ve_i(\vatot)\hache\vK$, and products of normalized connection coefficients with $\hache\vK$. Each derivative of an off-diagonal entry of $\hache\vK$ retains its symmetry factor, bounded by $(1+M)^N$, and the rolling bounds control the other factors by $\Phi_{2,0}$. Thus the normalized Codazzi components are bounded by $C(n,\Xi_{\ve})\Phi_{2,0}(1+M)^N\sqrt{\mathcal W}$. The two remaining normalized curvature blocks differ from the purely algebraic expressions $\hache^2(\vK_{ik}\vK_{jl}-\vK_{il}\vK_{jk})$ and $\hache\vbtot\vK-\hache^2\vK\circ\vK$ in the orthonormal frame by terms of size $\Obig_{n,\Xi_{\ve}}(\Phi_{2,0} \mathcal W)$. Since $\hache^2|\vK|_g^2 \lesssim_n\Phi_{2,0}(1+M)^N$ and $\mathcal W\lesssim_n(1+M)^N$, squaring in the Gauss--Codazzi formula and diagonalizing $\hache\vK^\sharp$ gives the desired estimate.

On a Kasner epoch all dominant brackets are bounded by $e^{- \hsub/2}$ and hence so are the gravitational and causal propagation brackets. We can express the polynomial in the eigenvalues of $\hache\vK^\sharp$ as
\be
 2\hache^4|\vK|_g^4+2\hache^4\Tr\big((\vK^\sharp)^4\big)+4\vbtot^2\hache^2|\vK|_g^2-8\vbtot\hache^3\Tr\big((\vK^\sharp)^3\big).
\ee
There is no term linear in the off-diagonal part of $\hache\vK^\sharp$ when this expression is expanded about its diagonal part: a trace of a product of diagonal matrices and one off-diagonal matrix vanishes. The squared off-diagonal entries are bounded by $\Xi_{\vS}^2 e^{- \hsub/2}$; the remaining factors in the quartic expression are bounded by a dimensional constant times $\Phi_{2,0}$. This gives the last bound.
\ese
\end{proof}

\paragraph{Future inextendibility.}

We use the bound~\eqref{eq:ibis-time-rate} on the triple and the bounds~\eqref{eq:inext-admissible-rates} on the amplitudes and the radius. The latter give $\Xi_{\va}+\Xi_{\vS}+2^sR_\infty^{-2}\leq e^{o(\hsub)}$. The former ensures that every $e^{-\varepsilon\hsub}$, $\varepsilon>0$, has finite moments of all orders, regardless of the duration of a bounce. Both conditions follow under the polynomial bounds of~\autoref{lem:standard-rolling-triples} for the two standard families.

\begin{theorem}[Future inextendibility along rolling observers]\label{thm:rolling-inextendibility}
Consider a pointed rolling development on $[t_0,+ \infty)$ satisfying the rolling bounds at order $2$ with the parameter bounds~\eqref{eq:rolling-parameter-bounds}, the growth condition~\eqref{eq:ibis-time-rate} on the triple and the parameter growth bounds~\eqref{eq:inext-admissible-rates}. Then the observer reaches infinite coordinate time in finite proper time, and the spacetime Kretschmann scalar is unbounded along the observer worldline.
The observer is thus \emph{future-inextendible} in the sense that there is no $C^2$ spacetime in which its causal past and worldline embed isometrically and in which the worldline admits a future endpoint through which it extends. If the hypotheses for convergence in~\autoref{prop:basic-bounds-frame} hold on the limiting normal line from some time onwards, then the Iwasawa frame and its dual along the observer converge to the same limits as on that line.
\end{theorem}
Boundedness of $\Phi_2$ alone does not ensure the growth comparisons in~\eqref{eq:ibis-time-rate} and~\eqref{eq:inext-admissible-rates}.
\phantomsection\label{rates:use:6835}

\begin{proof}
\bse
\noindent{\bf 1. \it Preliminary estimates.}
Let $x_*=\lim_{t\to\infty}\gamma(t)$. We use the decomposition into Kasner epochs and bounces at $x_*$. The radius bound in~\eqref{eq:rolling-parameter-bounds} gives wall separation on the whole development from $t_0$ onward by~\autoref{lem:rolling-wall-separation}.

The causal propagation bracket estimate already established in~\autoref{sec:development} reads
\bel{inext-light}
e^{\va^i- \vatot} \leq e^{-(n-1)\hsub}, \qquad 1\leq i\leq n.
\ee
By~\eqref{eq:fundamental-rolling-pointwise}, $W_A=e^{-2w_A\cdot\va}\leq1$ and $W_AW_B\leq e^{-4\hsub}$ if $A\neq B$. To estimate the moving derivatives we use the actual frame matrix $P^i_k=\ehat^{*i}(\ve_k)$. In~\eqref{eq:rolling-frame-columns} each $\wt{j}{k}$ is a product of dominant brackets. Thus the coefficients $\wt{j}{k}\vS_j{}^k$ and their first fixed-frame derivatives are bounded by $e^{o(\hsub)}$ by~\eqref{equa-allbounds} and~\eqref{eq:inext-admissible-rates}. The spatial domains are nested and $[\del_t,\ehat_l]=0$. Integrating successively in the column index, starting at the unit diagonal, gives
\be
 \|P\|_\infty+\|P^{-1}\|_\infty+
 \max_l\bigl(\|\ehat_l P\|_\infty+\|\ehat_l(P^{-1})\|_\infty\bigr)
 \leq e^{o(\hsub(t))}.
\ee
Indeed, a time integral of $e^{o(\hsub)}$ has the same bound since $\hsub$ is nondecreasing and $\log t=o(\hsub)$. The inverse is polynomial in the entries of $P$. Two moving derivatives of $\va$ involve only one derivative of $P$. In the pointwise curvature estimates below we use these bounds on the actual frame and its first derivatives. All factors outside the wall and light-speed exponentials then cost at most $e^{o(\hsub)}$, even if the prescribed upper bound $\Xi_{\ve}$ is larger.

Using $P$ in the light-speed estimate with~\eqref{inext-light}, we obtain $|\dot\gamma|_{g_{\ehat}}\leq e^{-(n-1)\hsub+o(\hsub)}$. Hence $d_{\ehat}(\gamma(t),x_*)\leq e^{-(n-1)\hsub(t)+o(\hsub(t))}$, by retaining an integrable factor $e^{-\varepsilon\hsub}$ and using monotonicity on the remaining exponential for arbitrarily small $\varepsilon>0$.

For the frame conclusion we compare the two points at fixed time $t$ along the spatial path $s\mapsto\gamma(s)$, $s\geq t$. By nestedness this path stays in $\Mcal_t$, and its limit $x_*$ belongs to the interior since $-r'>2\ell$. For $Q=P$ or $P^{-1}$ we obtain
\bel{eq:frame-moving-observer}
 |Q(t,\gamma(t))-Q(t,x_*)|
 \lesssim \|\ehat Q(t)\|_\infty\int_t^\infty|\dot\gamma(s)|_{g_{\ehat}}\,ds
 \leq e^{-(n-1)\hsub(t)+o(\hsub(t))}.
\ee
Thus the limits on the normal line in~\autoref{prop:basic-bounds-frame} give the limits along the observer. We use only a bound on the first spatial derivatives, without passing to a limit in them.

The admissibility inequality $\hsub(t)= \fsub(\hcomp(t))<\hcomp(t)/(4n^2)$ and the choice of lapse show that the remaining proper time of any timelike observer from time $t_{\rm in}$ is bounded by
\be
 \int_{t_{\rm in}}^\infty \vL(t,\gamma(t)) \,dt\leq
 \int_{t_{\rm in}}^\infty e^{-\hcomp(t)}\,dt<+ \infty .
\ee
\ese

\vskip.2cm
\noindent{\bf 2. \it Curvature generated by the gravitational wall.}
We take $\varepsilon>0$ with $4\varepsilon<5/4$. The factor~$4$ comes from the quartic curvature polynomial, and $5/4$ is the decay exponent of the error in~\eqref{Kre-grav-error} below. Suppose there are arbitrarily late times $t_\circ$ on the reference line labelled $x_*$ such that
\bse
\bel{inext-strong-wall}
 W_1(t_\circ,x_*)\geq e^{- \varepsilon\hsub(t_\circ)}.
\ee
We show that the Kretschmann scalar is then unbounded along the observer worldline. We set $H=\hsub(t_\circ)$ and work first on the reference line labelled $x_*$, with primes denoting time derivatives.

On the unit billiard-time interval starting at $t_\circ$ the wall form $w_1\cdot\va$ increases by at most a dimensional constant, since $\vb$ is bounded. The interval is thus contained in a gravitational bounce at late times, and all other dominant brackets are bounded by $e^{-5\hsub/2}$. We set
\be
 z= w_1\cdot\va, \qquad u= w_1\cdot\vb, \qquad d= 2C_1e^{-z}.
\ee
The dominant evolution equation and \autoref{prop:rolling-wall-coefficient} imply
\be
 \va' = \vb, \qquad \vb' = \frac12 d^2w_1+ \Obig(e^{-5\hsub/2 +o(\hsub)}),
 \qquad |C_1'|\leq e^{-5\hsub/2 +o(\hsub)}.
\ee
\ese
In particular, $u' =d^2 + \Obig(e^{-5\hsub/2 +o(\hsub)})$. Along the unit interval, $|C_1|$ remains comparable to its initial absolute value, which is at least $e^{- \hstop(t_\circ)}$, and $e^{-z}$ changes by at most a constant factor. Hence $u$ ranges over an interval of length at least
\bse
\be
 c_n d(t_\circ)^2 \geq e^{- \varepsilon H-o(H)}.
\ee
Furthermore the tangential velocity $v= \vb-uw_1/2$ and the normal energy $\mu^2=u^2 +d^2$ satisfy
\be
 v' = \Obig(e^{-5\hsub/2 +o(\hsub)}), \qquad
 (\mu^2)' = \Obig(e^{-5\hsub/2 +o(\hsub)}).
\ee

Indeed, $(\mu^2)'=2u(u'-d^2)+2d^2 C_1'/C_1$. The lower bound on $|C_1|$, the bound on the dominant brackets, and the preceding estimates give the stated remainder. Both the tangential velocity and the normal energy may therefore be frozen at $t_\circ$ with error $e^{-5H/2+o(H)}$ throughout the unit interval.

We now use the Bianchi II geometry of the preceding subsection. Write $j =n-1$, $k=n$, $q=d^2$. The normalized sectional curvatures are $k_{1j}=k_{1k}=q/4$, $k_{jk}=-3q/4$ (all others zero); the normalized Ricci entries are $r_1=q/2$, $r_j =r_k=-q/2$ (all others zero). The three possibly nonzero normalized Codazzi components, up to antisymmetry and overall sign, are

\be
 - \frac d2(2b^1-b^j-b^k), \qquad
 \frac d2(b^1-b^k), \qquad
 \frac d2(b^1-b^j).
\ee
Indeed, in the orthonormal frame with sole normalized commutator $dE_1$ in the directions $j,k$, the normalized connection coefficients are given by the Koszul formula. In the homogeneous diagonal model, the covariant derivative of the diagonal second fundamental form has normalized components $\Gamma_{li}{}^m(b^i-b^m)$, where $\Gamma_{li}{}^m$ denotes a normalized connection coefficient. Antisymmetrization over the derivative and last index gives the three displayed entries, each occurring twice in the sum of squares. Using the decomposition of the Kretschmann scalar in the preceding proof gives the following polynomial in $b$ and $q$:
\be
F(b,q) ={} 4\sum_{i<l}(b^ib^l+k_{il})^2 +4\sum_i(b^i(b_{\rm tot}-b^i)+r_i)^2 -2q\Big((2b^1-b^j-b^k)^2 +(b^1-b^k)^2 +(b^1-b^j)^2 \Big).
\ee
\ese
For the actual Einstein metric, uniformly on this gravitational interval, we obtain
\bse
\bel{Kre-grav-error}
 e^{-4\vatot} \operatorname{\mathbf{Kre}}(g^{(n+1)})
 =F(\vb,d^2)+ \Obig(e^{-5\hsub/4+o(\hsub)}).
\ee
To check this estimate, the normalized commutators differ from the single commutator of Bianchi II by $e^{-2 \hsub+o(\hsub)}$, since all other gravitational and causal propagation brackets are subdominant. Derivatives of their coefficients, including the active coefficient, carry an additional light speed factor. The normalized spatial curvature therefore differs from the Bianchi II expression by $e^{-2 \hsub+o(\hsub)}$. The off-diagonal part of $\hache\vK^\sharp$ is bounded by $e^{-5\hsub/4+o(\hsub)}$, since all symmetry brackets are inactive. Its normalized spatial derivatives, as well as the derivatives of its diagonal entries, carry light speed factors. Substitution into the Gauss--Codazzi formula proves~\eqref{Kre-grav-error}.

With $v$ and $\mu^2$ frozen at $t_\circ$, the expression $F(v+uw_1/2,\mu^2-u^2)$ is a polynomial of degree~$4$ in $u$, with leading coefficient $24$, independently of $v,\mu$ and the dimension. The coefficient is obtained by substituting $b= w_1/2$, $q=-1$ into the homogeneous polynomial above. The spatial, time and mixed contributions are respectively $6$, $6$ and $12$. For any quartic polynomial $f$ with leading coefficient $24$, the fourth forward difference with step $L/4$ equals $4!\,24(L/4)^4$. Its absolute value is at most $16\sup_I|f|$ on any interval $I$ of length $L$, giving the lower bound $\sup_I|f|\geq cL^4$ with a universal $c>0$. Since $4\varepsilon<5/4$ and the actual $u$ spans an interval of length at least $e^{- \varepsilon H-o(H)}$, freezing $v,\mu$ and using~\eqref{Kre-grav-error} gives some time on the unit interval at which
\be
 \big|e^{-4\vatot} \operatorname{\mathbf{Kre}}(g^{(n+1)})(t,x_*)\big|\geq e^{-4\varepsilon H-o(H)}.
\ee
The first spatial derivative bounds of the rolling variables and the light speed estimate give
\be
 |F(\vb,d^2)(t,\gamma(t))-F(\vb,d^2)(t,x_*)|
 \lesssim_n e^{o(\hsub(t))}d_{\ehat}(\gamma(t),x_*)
 \leq e^{-(n-1)\hsub+o(\hsub)}.
\ee
\ese
 The curvature remainder in~\eqref{Kre-grav-error} is uniform on the corresponding spatial section. The same lower bound (with an immaterial constant) thus holds at $(t,\gamma(t))$. Since $\vatot\geq\hcomp(t)>4n^2 \hsub(t)\geq4n^2H$, the absolute value of the unnormalized Kretschmann scalar tends to $+ \infty$ along these times. No lower bound on the incoming normal velocity was used.

\vskip.2cm
\noindent{\bf 3. \it The case of a small gravitational bracket at all late times.}
It remains to consider the case $W_1(t,x_*)<e^{-\varepsilon\hsub(t)}$ for all sufficiently large $t$. By~\eqref{eq:rolling-parameter-bounds} and the two growth conditions~\eqref{eq:ibis-time-rate} and~\eqref{eq:inext-admissible-rates}, the prescribed radius~\eqref{mathringR-3-value} satisfies $r(t)\lesssim e^{-(n-2)\hsub(t)+o(\hsub(t))}$ by the same integration argument as in Step~{\bf 1}. Thus the spatial fluctuation of each wall height tends to zero by~\eqref{equa-KDJ39}. Since the other gravitational and causal propagation brackets are subdominant, the maximum of all these brackets is bounded by $e^{-\varepsilon\hsub+o(\hsub)}$ throughout the development. The normalized curvature estimate and the evolution equation for $\hache\vK^\sharp$ in the proof of~\autoref{prop:Kasner-symmetry-era} give the following estimate on the reference line labelled $x_*$
\bse
\be
 |\del_t(\hache\vK^\sharp)|_g\leq e^{- \varepsilon\hsub+o(\hsub)} .
\ee
We evolve an orthonormal spatial frame $Y$ by $\del_tY=\hache\vK^\sharp Y$ and write $b=Y^{-1}(\hache\vK^\sharp)Y$. Then $\del_t b=Y^{-1}\del_t(\hache\vK^\sharp)Y$. In view of~\eqref{eq:ibis-time-rate} and~\eqref{eq:inext-admissible-rates}, the last source bound has finite first time moment, and hence there is a symmetric limiting matrix $b_\infty$ with
\be
 b\longrightarrow b_\infty, \qquad
 \int^{+ \infty} |b-b_\infty| \, dt < + \infty.
\ee
The Hamiltonian constraint gives $\Tr(b_\infty^2)=(\Tr b_\infty)^2$, since the normalized spatial scalar curvature tends to zero. Also $\Tr b_\infty>0$: otherwise $\vatot' = \Tr b$ and the integrable error would force the volume exponent to stay bounded or tend to minus infinity, contradicting compression.

If $b_\infty$ has at least two nonzero eigenvalues, the positive Kasner polynomial of its eigenvalues is a positive limit of the normalized Kretschmann scalar by \autoref{prop--roll-curv}. In the Iwasawa orthonormal frame, each component of the volume-rescaled Weingarten map is a diagonal velocity or a product of a shear scalar with half a symmetry exponential. By the order-$2$ bounds, its first frame derivatives have size $e^{o(\hsub)}$ (using the bound on the dominant brackets). Integrating along the radial segment from $\gamma(t)$ to $x_*$ and using the distance estimate in Step~{\bf 1}, we find that the polynomial in the traces of its powers differs by at most $e^{-(n-1)\hsub+o(\hsub)}$ between these two points. Together with the uniform curvature remainder, this proves that the same positive normalized limit holds along the observer, whose spacetime Kretschmann scalar tends to $+ \infty$.

We finally exclude a flat Kasner limit. If $b_\infty$ has rank one, its sole nonzero eigenvalue is $\Tr b_\infty>0$. In any fixed spatial coordinate system about $x_*$, let $Z=e^{- \vatot}Y$ be the matrix of the rescaled orthonormal frame. Its evolution is
\be
 Z' =Z(b-(\Tr b)I),
\ee
\ese
whereas~\eqref{inext-light} and the change-of-frame bounds imply $Z\to0$ as $t\to + \infty$. To see the contradiction, set $A_\infty=b_\infty-(\Tr b_\infty)I$. This symmetric matrix is nonpositive, with one zero eigenvalue. The remainder $D=b-(\Tr b)I-A_\infty$ is integrable. At a sufficiently late time $t_{\rm late}$ choose a unit vector $v_0$ in the kernel of $A_\infty$ and solve
\bse
\be
 v' =(A_\infty+D)v, \qquad v(t_{\rm late})=v_0.
\ee
Since $A_\infty \leq 0$, we have $|v(t)|\leq e^{\int_{t_{\rm late}}^t|D|}$. If $\Pi$ denotes the orthogonal projection onto the kernel, then
\be
 |\Pi v(t)-v_0|\leq
 e^{\int_{t_{\rm late}}^\infty|D|} \int_{t_{\rm late}}^\infty|D|<1/2
\ee
\ese
by choosing $t_{\rm late}$ large enough. Since $Z(t_{\rm late})$ is invertible and the matrix $b-(\Tr b)I$ is symmetric, $v$ is a fixed linear combination of the columns of $Z^T$. The conclusion $Z\to0$ is impossible. This excludes the flat Kasner limit.

In the first case the changing curvature profile during gravitational bounces gives unbounded curvature along a sequence of times. In the second case the Kretschmann scalar tends to positive infinity. A $C^2$ extension through a future endpoint of the observer would give continuous, and hence locally bounded, curvature invariants along the extended worldline, which is a contradiction.
\end{proof}

\subsection{Gravitational bounces and the limiting velocity}

\paragraph{The alternative for the limiting velocity.}
We use the growth conditions~\eqref{eq:ibis-time-rate} and~\eqref{eq:inext-admissible-rates} assumed in~\autoref{thm:rolling-inextendibility}. Along the normal line through $x_*=\lim_{t\to\infty}\gamma(t)$, the velocity has a limit. If this limit is nonzero, every wall height grows linearly. If it vanishes, the volume-rescaled Weingarten map cannot approach a Kasner limit of positive trace. This forces the gravitational wall to become active at arbitrarily late times.

The duration estimate~\eqref{eq:finite-passage} uses the additional power bounds of~\autoref{prop:finite-passage}. Here we only need the rates for future inextendibility.

\begin{proposition}[Infinitely many gravitational bounces]\label{cor---inf-grav-boun}
Under the hypotheses of~\autoref{thm:rolling-inextendibility}, the limit of $\vb(t,x_*)$ exists. The observer experiences infinitely many gravitational bounces if and only if this limit is zero. In that case one has
\bel{eq:late-gravitational-height}
 \liminf_{t\to\infty}\frac{w_1\cdot\va(t,x_*)}{\hsub(t)}=0 .
\ee
In particular, for $3\leq n\leq9$ there are infinitely many gravitational bounces.
\end{proposition}
\phantomsection\label{rates:use:6993}

\paragraph{The role of the dimension.}
For $n\geq10$ the open chamber contains future null directions by~\autoref{prop:chamber-future}. The nonzero alternative then gives a final Kasner epoch. We realize this alternative in~\autoref{sec:high-dimensions} by choosing data for which every wall height increases from the initial slice.

\begin{proof}
\noindent{\bf 1.} \emph{The limit of the velocity.}
We follow the proof of~\autoref{prop:basic-bounds-vbinfty}. In the proof of~\autoref{lem:squeezing-acceptable} we use the frame and derivative bounds of Step~1 of~\autoref{thm:rolling-inextendibility}. The relative errors are then bounded by $e^{-2\hsub+o(\hsub)}$, hence by $\Obig_N((1+t)^{-N})$ for every $N$. In particular $\vb$ is timelike at late times and is future oriented by the compression bound $\vbtot\geq\del_t\hcomp>0$. Contracting the velocity equation with a fixed interior timelike vector as in the integrated squeezing estimate~\eqref{intUdomplus}, we find a sufficiently late $t_{\rm late}$ such that
\bse
\be
 \int_{t_0}^\infty\Ucal_{\dom}(t,x_*)\,dt<\infty,\qquad
 |\del_t\vb|\lesssim_n\Ucal_{\dom}\quad(t\geq t_{\rm late}).
\ee
Consequently $\vb\to \vb_\infty$ and $\va/t\to \vb_\infty$. The constraint along a sequence where $\Ucal_{\dom}\to0$ gives $G(\vb_\infty,\vb_\infty)=0$, and the wall inequalities give $w_A\cdot \vb_\infty\geq0$.

Suppose $\vb_\infty\ne0$. In the equation for $G(\vb_\infty,\vb)$, the walls with $w_A\cdot \vb_\infty=0$ make no contribution to the dominant sum. All remaining terms in that sum decay exponentially since $\log\Xi_{\vS}=o(t)$. Integrating from $t$ to infinity and using causality and boundedness of $\vb$, we obtain
\be
 \Ucal_{\dom}\lesssim-G(\vb,\vb)\lesssim_{\vb_\infty}-G(\vb_\infty,\vb)
 \lesssim(1+t)^{-3}.
\ee
\ese
The middle inequality follows by resolving $\vb$ along two null directions, one of them $\vb_\infty$, and their spacelike orthogonal complement. It follows that $\vb-\vb_\infty=\Obig((1+t)^{-2})$ and $\va-t\vb_\infty=\Obig(1)$. By the wall comparison~\eqref{eq:wall-potential-comparison} and $e^{2\hstop}\leq(1+t)^{1/2}$ at late times, $W_A\leq e^{2\hstop}\Ucal_{\dom}\to0$ for every $A$. Thus a bounded wall height is impossible and $w_A\cdot \vb_\infty>0$ for every wall. Since $\hsub=o(t)$, the trajectory remains in a Kasner epoch at late times. For $3\leq n\leq9$ this alternative is excluded by~\autoref{prop:chamber-future}.

\vskip.2cm
\noindent{\bf 2.} \emph{Returns to the gravitational wall.}
Suppose $\vb_\infty=0$. If the lower limit in~\eqref{eq:late-gravitational-height} were positive, then $W_1<e^{-\varepsilon\hsub}$ eventually for some sufficiently small $\varepsilon>0$. Step~3 of the proof of~\autoref{thm:rolling-inextendibility} would give a strictly positive limit for the trace of the volume-rescaled Weingarten map. This contradicts $\vbtot\to0$. The lower limit is nonnegative by the bound on $W_1$ in Step~1, which proves~\eqref{eq:late-gravitational-height}. By~\autoref{lem:rolling-wall-separation}, times when $w_1\cdot\va<\hsub/4$ belong to gravitational bounces.

It remains to exclude a single gravitational bounce lasting forever. On such a passage the normal acceleration satisfies
\be
 \del_t(w_1\cdot\vb)=4C_1^2 W_1+\Obig_N((1+t)^{-N})
\ee
for every $N$, since all other walls are inactive. Integrating towards infinity and using $w_1\cdot\vb\to0$ gives $w_1\cdot\vb\leq C(1+t)^{-2}$. Hence $w_1\cdot\va$ is bounded above. On this passage the active wall bound and~\autoref{def:rolling-triple} give $|C_1|\geq e^{-\hstop}\geq(1+t)^{-1/4}$ at late times. Thus $\Ucal_{\dom}\geq C_1^2 W_1\gtrsim(1+t)^{-1/2}$, contradicting integrability in Step~1. The arbitrarily late returns therefore occur on infinitely many distinct passages.
\end{proof}

\Needspace{15\baselineskip}
\part{Existence and stability of pointed rolling developments}
\label{part:2}

\section{Rolling conditions, Gevrey norms and main results}
\label{sec:linear-objectives}
\label{sec:continuation-statements}

\subsection{The reference development and the fundamental rolling conditions}
\label{subsec:rolling-rates}

\paragraph{Objective.}
We study existence and linear stability for pointed rolling developments in spatial dimensions $3\leq n\leq9$. After introducing the rolling conditions for truncated Gevrey norms of the solution and its linearization, we state the existence and linear stability results in Theorems~\ref{thm:rolling-existence-conditional} and~\ref{thm:rolling-linear-stability} below. We combine energy and pointwise estimates on the same shrinking balls to control the evolution through successive Kasner epochs and bounces. For the initial family of \autoref{part:3} in dimensions $4\leq n\leq 9$, we prove both estimates up to a first geometric failure in~\autoref{thm:cusp-closure} below. We deduce the bound on cusp excursions from sufficiently strong ridge separation in~\autoref{lem:position-growth} below. With the weaker separation in~\eqref{eq:rates-ridge} we check it separately. We recover the relative velocity bounds from the equations. In dimension $n=3$ a spatial derivative of the time integral of the active wall bracket can enter another dominant coefficient directly. In~Sections~\ref{sec:three-bootstrap} and~\ref{sec:three-returns} we establish estimates on the reached intervals, with a larger common amplitude for the shear and torsion. In dimension $3$, the deterministic continuation criterion uses a single test of the incoming logarithmic derivatives, and for comparison of different data we estimate the variation at each fixed spatial order. The measure of the data and centers for which these bounds cease to hold is studied in Part~\ref{part:4}. The persistence of the dominant walls is treated separately in Sections~\ref{sec:wall-persistence-higher} and~\ref{sec:three-transfers} of Parts~\ref{part:3} and~\ref{part:4}, respectively. We refer to~\autoref{subsec:intro-stability} for an overview.

\paragraph{Continuation under the geometric and incoming derivative bounds in dimension $3$.}
The geometric bounds are imposed on the evolving balls. At a free cut one may restore the wall coefficient margins by a spatially constant change of frame. The derivative bound~\eqref{eq:observed-speed-profile} concerns the logarithms of the active coefficients at the centers of the entrance balls, in the initial frame. Each summand uses the speed measured at its own entrance and the speed at the current entrance. Thus one can decide whether to continue before knowing the next exit. The estimates are uniform on the resulting intervals, whose lengths may depend on the data and the center.

We fix the observer and the balls as in the first two items of~\autoref{def:rolling-region}. For the linearized equations we are given a pointed rolling development. For the nonlinear equations we impose the fundamental rolling conditions on the balls and propagate bounds on derivatives from the initial slice. The first-variation estimate in~\autoref{sec:linearized-energy} uses the order-two hypotheses of~\autoref{prop:basic-bounds-timelike} and the relative error bound at order two~\eqref{eq:energy-scale-small}. Higher derivatives of the reference enter the commutators in~\autoref{sec:energy}. The propagation of these bounds for the solution itself is part of the nonlinear continuation problem.
\par

\paragraph{Compression, wall heights and ridge separation.}
We fix an admissible rolling triple $(\fsub,\hcomp,\hstop)$ as in~\autoref{def:rolling-triple}. The triple prescribes the ridge thickness, the compression rate and the lower bound at an active wall. The billiard decomposition of the pointed rolling development, introduced in \autoref{def:billiard-decomposition}, uses $\hsub=\fsub\circ\hcomp$. Among the admissibility criteria, we use~\eqref{eq:basic-rate-bounds} and~\eqref{hsub-is-big} throughout and specify where decay estimate~\eqref{eq:triple-bracket-decay} or the estimate at a moving entrance~\eqref{eq:triple-entrance} enters the argument. The inequalities below concern the solution on each slice. Its regularity at the initial time is specified separately.

We distinguish the fundamental rolling conditions of~\autoref{def:pointwise-rolling-regime} from the bounds on derivatives that we will establish below. At each time $t$ and each $x\in\Mcal_t$, the compression inequalities, the nonnegative wall-height condition and the ridge inequality~\eqref{eq:fundamental-rolling-pointwise} read

\bse\label{std-rolling-fun}
\bel{eq:rolling-geometry}
\aligned
\hcomp(t)&\leq\vatot,\qquad \del_t\hcomp(t)\leq\vbtot,\\
0&\leq w_A\cdot\va,\qquad A\in\Acal,\\
\fsub(\vatot)&\leq (w_A+w_B)\cdot\va/2,\qquad A\neq B\in\Acal.
\endaligned
\ee
and either one of the two wall conditions
\bel{eq:rolling-coefficients}
\aligned
& \text{for some } A\in\Acal, \quad |C_A| \geq e^{-\hstop} \text{ and } w_A\cdot\va \leq \fsub(\vatot),
\\
& \text{or, for all } A\in\Acal, \quad |C_A| \geq e^{-\hstop},
\endaligned
\ee
\ese
where we recall that $C_1=\frac12 \vT^1{}_{(n-1)n}$ and $C_j=\frac12 \vS_{j-1}{}^j$ for $2 \leq j\leq n$.

The compression inequalities in~\eqref{eq:rolling-geometry} bound the volume exponent and its time derivative from below, and the monotonicity of $\fsub$ gives $\fsub(\vatot)\geq\hsub(t)$. The nonnegative wall-height condition gives $e^{-2\,w_A\cdot\va}\leq 1$, so products of wall brackets are bounded by any of their factors.  The ridge inequality bounds the mean of any two distinct wall heights from below. In the first of the two wall conditions~\eqref{eq:rolling-coefficients}, the selected wall may depend on the spacetime point. Its height is no greater than any other wall height, by the ridge inequality. Thus the coefficient of a largest wall bracket has the prescribed lower bound, even though other wall coefficients may vanish. In the second alternative all wall coefficients have this lower bound, and in particular this is required when the trajectory is far from all walls (all wall heights exceed $\fsub(\vatot)$). In fact, along every normal flow line, $\del_t(\vatot-\hcomp)=\vbtot-\del_t\hcomp\geq0$. The initial margin for the position therefore persists as long as the velocity inequality holds. The same argument applies to $\vartheta\vatot-\hcomp$ for the strengthened inequalities below.

\paragraph{Margins in the fundamental rolling conditions.}
We start with vacuum data satisfying the fundamental rolling conditions~\eqref{std-rolling-fun} with strict margins. For $0<\vartheta<1$ we prescribe the following \niceword{rolling margins}
\bel{eq:rolling-strengthened}
\aligned
\hcomp(t)&\leq\vartheta\vatot,\qquad \del_t\hcomp(t)\leq\vartheta\vbtot,\\
0&\leq w_A\cdot\va,\qquad A\in\Acal,\\
\fsub(\vatot)&\leq\tfrac{\vartheta}{2}(w_A+w_B)\cdot\va,
 \qquad A\neq B\in\Acal,\\
&\text{either }\ \vartheta|C_A|\geq e^{-\hstop}\ \text{ and } w_A\cdot\va\leq\vartheta\fsub(\vatot)\quad\text{for some }A\in\Acal,\\
&\text{or }\ \vartheta|C_A|\geq e^{-\hstop}\quad\text{for all }A\in\Acal .
\endaligned
\ee
Thus the factor $1/2$ in the ridge average is unchanged, and $\vartheta$ measures the margin in the rate-dependent inequalities. The nonnegative wall-height condition is not rescaled. To select an open set of initial data we impose strictly positive wall heights, uniformly on the initial ball. At the initial time we may choose $\vartheta=1/2$. In the first wall alternative the upper bound also has a margin, so that the alternative is stable under small changes of the data. A margin uniform on the entire spatial ball is required in the continuation argument. We do not require the initial factor $1/2$ to persist: at a finite endpoint a uniform factor $\vartheta<1$, possibly closer to one, is sufficient for the geometric part of continuation.

\paragraph{Rates for the long-time estimates.}
We keep the three rates of~\autoref{def:rolling-triple} free until a particular estimate calls for a comparison. The switching times depend on $\hsub$, whereas the separation at the actual position uses $\fsub(\vatot)$. At the common levels~\eqref{eq:common-switching}, changing the thickness in~\eqref{eq:single-ridge-law} preserves the decomposition of a given trajectory and the spatial radius for a fixed frame bound. The factor~\eqref{eq:inverse-radius-factor} can still change.

For any compression rate with $\inf_{t\ge t_0}t\,\del_t\hcomp(t)/\hcomp(t)>0$, the second compression inequality gives $\vbtot^{-1}\lesssim(2+t)/\hcomp(t)$ with a constant controlled by the reciprocal of this infimum. For general rates a weaker estimate suffices. Under the hypotheses of~\autoref{prop:basic-bounds-timelike}, the velocity equation~\eqref{eq:relative-wall-remainders} gives $|\del_t\vbtot|\leq C_n\Ucal_{\dom}\leq C_n\vbtot^2$ since $\Phi_{2,\mathrm{rel}}<1$. Integrating the derivative of $1/\vbtot$ along each normal flow line gives
\be
 \sup_{\Mcal_t}\vbtot^{-1}\leq\sup_{\Mcal_{t_0}}\vbtot^{-1}+C_n(t-t_0).
\ee
This part of the velocity comparison~\eqref{eq:rolling-velocity-comparison} thus holds without the smallness needed for monotonicity.

\paragraph{Initial Kasner epoch.}
For simplicity we start strictly inside a Kasner epoch. On the initial slice we impose the \niceword{initial Kasner condition}
\bel{eq:initial-kasner-cut}
 w_A\cdot\va(t_0,x)>\fsub(\vatot(t_0,x)),\qquad A\in\Acal,\quad x\in\Mcal_{t_0}.
\ee
Thus every coefficient initially satisfies $|C_A|\geq e^{-\hstop}$ by the second of the two wall conditions~\eqref{eq:rolling-coefficients}. The reference point lies above both switching levels of~\autoref{def:billiard-decomposition}. This stronger height requirement concerns only the initial data. During the evolution we keep $w_A\cdot\va\geq0$. By continuity $t_3>t_2$ if a first bounce occurs. Every subsequent entrance, including the first, takes place at the prescribed height. No restriction is placed on the length of the initial Kasner segment. If the observation precedes the first entrance, we compare the solution with free motion only up to the observation time.

\paragraph{Choice of the initial scale.}
For the application in Parts~\ref{part:3} and~\ref{part:4} we take a family with fixed comparison constants on the entire initial region, writing $Y=-G(\va,\vb)$ and $\rho^2=-G(\va,\va)$. We use
\bel{eq:balanced-scales}
 \rho_0^2\asymp 2+t_0\asymp L^2,\qquad
 1/4<Y(t_0)<3/4,\qquad \vbtot(t_0)\leq C .
\ee
We first fix a sufficiently small coefficient $c_{\rm comp}>0$ in~\eqref{eq:common-switching} and take $L$ large after fixing the exponents. Under the bootstrap bounds of the two results cited here, this choice gives the strict compression estimates of~\autoref{prop:strict-compression} below. It also gives the incoming sign and a quantitative lower bound for the normal speed at every entrance reached by the solution in~\autoref{cor:uniform-entry} below, without imposing a separate lower bound on that speed. The general statements below do not require this choice.

\subsection{Truncated Gevrey norms, pointwise bounds and weighted energies}
\label{subsec:truncated-integral-gevrey}

\paragraph{Truncated Gevrey norms.}
We use the pointwise norm and seminorm of~\autoref{subsec:truncated-pointwise-gevrey}. On the same spatial slice $\Mcal_t$, with the same fixed frame $\ehat$, order $s>1$, radius $R>0$ and truncation $N\in\mathbb N\cup\{0,+\infty\}$, we introduce the \niceword{truncated integral Gevrey norm}
\bel{eq:truncated-Gevrey-norms}
 \|f\|_{G^2_{s,R|N}}^2\coloneqq\sum_{J=0}^N\sum_{|I|=J}\frac{R^{2J}}{(J!)^{2s}}\|\ehat_I f\|_{L^2(\Mcal_t,d\vol_{\ehat})}^2.
\ee
For pointwise bounds on collections we take the maximum over scalar components. In the integral energies we sum the squared component norms, {as specified} in~\autoref{sec:energy}. The sum over orders in the pointwise norm and the square sum over multi-indices are chosen to make the mixed integral and pointwise products bounded at the same radius, uniformly in the truncation order. At finite $N$ these are weighted Sobolev and $W^{N,\infty}$ norms, and when $N=+\infty$ we omit the truncation index. We absorb a growth factor per derivative by dividing the radius by that factor. A further fixed reduction gives a geometric margin when summing separate bounds over the orders. Growth independent of $J$ enters the amplitude, leaving the Gevrey order $s$ unchanged. We use the fixed reference frame in the pointwise and energy bounds below, with truncation orders $\Kmax(t)$ and $\Nhigh$, respectively. The calculus rules for these norms are developed in~\autoref{sec:Sobolev}.
At fixed $N$ on the same ball with the same frame the logarithm of either norm is convex in $\log R$ for nonzero $f$. Indeed, each block of order $j$ is proportional to $R^j$. At $R=R_1^{1-\theta}R_2^\theta$, $0<\theta<1$, H\"older's inequality over the orders gives the geometric interpolation bound, applied to the squares for the integral norm. Monotone convergence gives the same estimate at infinite order when both norms are finite. Interpolation does not change the ball or the truncation order.

\paragraph{Pointwise bounds.}
We use the billiard decomposition of~\autoref{def:billiard-decomposition} with $\qnum(t)=q$ throughout the epoch and passage starting at $t_{2q}$, up to but excluding the next exit. To quantify the growth of spatial derivatives we introduce two functions.

\begin{definition}\label{def:hder-Kmax}
Fix $s>1$ and a constant $0<\deltab<1$ bounding both $\vbtot$ and the absolute values of the velocity components. One chooses $\Cen$ uniformly over the reference intervals, before fixing the cutoff. It must dominate the linear growth coefficient $C_{\rm lin}$ of~\eqref{Cen-value}. For the nonlinear energy,~\eqref{eq:five-choice} gives a sufficient choice using the passage bound of~\autoref{prop:finite-passage}. The \niceword{inverse radius factor} is
\bel{eq:inverse-radius-factor}
\hder(t) \coloneqq \frac{t}{\hcomp(t)} \Bigl( \frac{\deltab t}{\fsub(\deltab t)} + \qnum(t)\Bigr) , \qquad t\in[t_0,+ \infty) ,
\ee
and the \niceword{maximum pointwise order} is the piecewise constant function $\Kmax:[t_0,+\infty)\to\mathbb N_{\geq 2}$ defined by
\bel{eq:maximum-pointwise-order}
\Kmax(t) = \Bigl\lfloor \frac{\Cen\,\deltab}{(s-1)} t_{2q} + \frac{2s}{s-1} \Bigr\rfloor , \qquad t\in[t_{2q},t_{2q+2}) , \qquad q\geq 1 .
\ee
Until the next exit is reached, one keeps the value of $\Kmax$ prescribed at $t_{2q}$, including on an unfinished bounce or a final Kasner epoch.
\end{definition}

\paragraph{A smaller cutoff for the transfer in dimension $3$.}
We distinguish the orders needed to absorb the energy growth from the cost of a spatial derivative. For the logarithmic thickness in~\eqref{eq:single-ridge-law} and $1<s<2$, we also use the following cutoff on the same intervals
\bel{eq:smaller-frozen-order}
 K_q^{(s)}=\bigl\lfloor C_K D_q^{1/s}+C_0\bigr\rfloor,\qquad
 D_q=2+t_{2q},\qquad C_K>0 .
\ee
We take $C_0$ large enough to include the fixed Sobolev shifts and the initial orders used in the estimates. The comparison in~\autoref{cor:smaller-cutoff-energy} below allows any fixed $C_K>0$ for a sufficiently late start. We do not identify $C_K$ with $\Cen$. We use~\eqref{eq:smaller-frozen-order} for the logarithmic ridge thickness in~\autoref{sec:three-bootstrap} and~\autoref{sec:three-returns}. {In Part~\ref{part:4}, references to~\eqref{eq:three-entry-log-first} and~\eqref{eq:three-frozen-cutoff-range} retain this same cutoff for logarithmic thickness. Elsewhere we use~\eqref{eq:maximum-pointwise-order} unless specified otherwise.} The old value applies through the left trace, including when a bounce is interrupted.

In the transfer argument we first estimate the velocity at the switching times at radius $R_{\vb}$. We then estimate shear and torsion at $R_{ST}\leq R_{\vb}$, on the same balls. We keep $R_2$ for the energy. The orders remain $K-1$ for $\vb,\vS,\vT$ and $K$ for $\va,P,P^{-1}$ with either cutoff. A bound required at $R_\infty$ can be recovered by restriction only if the corresponding radius is at least $R_\infty$. The velocity estimate uses provisional bounds on the active coefficient, as specified after~\eqref{eq:velocity-shifts}.
The restriction of each norm to the smaller radius is used only while the corresponding estimates are available. For $n=3$ we use the conditional criterion of~\autoref{prop:continuation-observed-speeds} below.
\phantomsection\label{rates:use:7319}

In the billiard gauge we write $U=(\vS,\vT,\va,\vb,P)$, where $P^i_j=\ehat^{*i}(\ve_j)$ and $\vL=e^{-\vatot}$. The coframe is determined by $P^{-1}$. In all component norms of the solution, including truncated norms, we measure the \emph{off-diagonal parts of both matrices}. Thus
\be
 \|U\|=\|(\vS,\vT,\va,\vb,P-\Id,P^{-1}-\Id)\|.
\ee
We use the same convention for component estimates, derivatives and differences, with each operator applied to both matrices. The weighted energy is defined separately in~\eqref{eq:rolling-Gevrey-energy-correct}. In the oscillatory regime, for $1\leq\Klow\leq\Kmax(t)$ we use the same differential orders as in~\eqref{equa-allbounds}. The \niceword{pointwise Gevrey bounds} on the whole ball are
\bel{std-rolling-high}
\aligned
 \|\vS,\vT\|_{G^\infty_{s,R_\infty|\Klow-1}}&\leq\deltab\,\hder(t),&
 \|\vb\|_{G^\infty_{s,R_\infty|\Klow-1}}&\leq\deltab,\\
 \|P,P^{-1}\|_{\dot G^\infty_{s,R_\infty|\Klow}}&\leq\deltab,&
 \|\va\|_{G^\infty_{s,R_\infty|\Klow}}&\leq\deltab\,t.
\endaligned
\ee
Here $R_\infty(t)>0$ is nonincreasing and will be determined by the estimates. The order-zero frame bound is given separately in~\eqref{std-rolling-zero}.
{We fix $R_0$ below the initial Gevrey radius. In~\eqref{std-rolling-high}, $\hder$ bounds the amplitude of the shear and torsion. The cost of an additional derivative is determined by $1/R_\infty$. These two roles coincide up to a constant when $R_\infty=R_0/\hder$. We allow the energy and transfer estimates to determine a smaller radius.}
The product estimates use the same radius. The seminorm omits the constant diagonals. We bound both matrices separately at order zero. In the oscillatory regime the first of the following \niceword{zero-order bounds} describes the growth at free times of the shear and torsion components affected by repeated bounces for $4\leq n\leq9$. For $n=3$ we also allow the weaker estimate~\eqref{eq:three-zero-target}. {The frame bounds are common to all these cases. For the prepared data in dimension $3$, \autoref{prop:energy-through-restorations} below uses~\eqref{eq:restoration-shear-only} in place of both separate order-zero bounds on shear and torsion.} We use
\bel{std-rolling-zero}
\aligned
\max\bigl(|\vS_1{}^{n-1}|,|\vS_1{}^n|,\max_{2\leq i\leq n,\ j\neq i}|\vT^{i-1}{}_{ij}|\bigr)&\lesssim\qnum(t),\\
\max_{(i,j)\not\in\{(1,n-1),(1,n)\}}|\vS_i{}^j|,\quad
\max_{i,j,k;\ i\not\in\{j-1,k-1\}}|\vT^i{}_{jk}|&\lesssim1,\\
\max_{i,j}\bigl(|\ehat^{*i}(\ve_j)-\delta^i_j|,|\ve^{*i}(\ehat_j)-\delta^i_j|\bigr)&\leq \Xi_{\ve} .
\endaligned
\ee
All indices here are in their admissible ranges. In this part we take the same constant $\Xi_{\ve}\geq1$ for both matrices, chosen from the initial bounds and rates as in~\autoref{prop:frame-data} below. The order-zero frame bound is the one needed in the rolling bounds~\eqref{equa-allbounds}. On a final Kasner epoch with nonzero limiting velocity, the pointwise bounds on $\va,\vb$ at order zero are instead $|\va|\lesssim1+t$, $|\vb|\lesssim1$ (cf.~\autoref{prop:basic-bounds-vbinfty}), and the higher-order Sobolev bounds are considered separately.

\bei
\item \emph{Dimensions $4\leq n\leq9$.} The bound in the first line of~\eqref{std-rolling-zero} grows at most linearly with the number of completed passages. More precisely, we use $C\qnum(t)$ at free times and $C(\qnum(t)+\sqrt{2+t})$ during a bounce (see~\autoref{subsec:common-bootstrap} and~\autoref{thm:cusp-closure} below).
\item
\emph{Dimension $n=3$.} At wall $1$ the spatial derivative of the wall integral affects the coefficient of wall $2$, and at wall $2$ it affects that of wall $1$. In the general continuation criterion we therefore allow the following replacement for the first line of~\eqref{std-rolling-zero}
\bel{eq:three-zero-target}
\aligned
 &\max\bigl(|\vS_1{}^2|,|\vS_1{}^3|,\max_{2\leq i\leq3,\ j\ne i}|\vT^{i-1}{}_{ij}|\bigr)
 \\
 &\lesssim
 \begin{cases}
 \qnum(t)^2(\log t)^2,&\text{at free times},\\
 \big(\qnum(t)^2+\sqrt{2+t}\big)(\log t)^2,&\text{during a bounce}.
 \end{cases}
\endaligned
\ee
For the quadratic target the other shear and torsion bounds in~\eqref{std-rolling-zero} are unchanged. For the weaker continuation criterion used in Part~\ref{part:4}, we discard \emph{both} separate order-zero bounds for shear and torsion in~\eqref{std-rolling-zero} and use the single amplitude $\Xi_{\vS}=\deltab\hder$ from~\eqref{std-rolling-high} for every component, also at order zero. The two frame bounds and the remaining pointwise Gevrey bounds are unchanged. These targets concern estimates to be propagated. The lower bounds on the wall coefficients remain part of the fundamental rolling conditions. For the two coupled coefficients,~\eqref{eq:three-product-free-cut} separates the estimate of their product from division by the active coefficient. We derive sufficient conditions for both bounds in~\autoref{subsec:three-quadratic}. The weaker free amplitude in~\eqref{eq:three-relaxed-free} also suffices for the Gevrey and continuation estimates. For the logarithmic ridge thickness we can leave the growth at free times unspecified. In~\autoref{prop:three-functional-growth} below we determine it from the sum of the transfers and distinguish it from the additional cost during a bounce.
\eei

The amplitudes in~\eqref{std-rolling-high} are $\deltab\hder$ for shear and torsion, $\deltab t$ for the exponents and $\deltab$ for the velocities and the positive-order frame seminorm. Thus $\va-t\vb$ has amplitude $2\deltab t$. We keep $s$ fixed. The product $R_\infty(t)\hder(t)$ measures the radius available after allowing for the growth in~\eqref{eq:inverse-radius-factor}. A fixed factor can be included in $R_0$. Any further loss must be accounted for in the estimates.
{For the reflection estimate of~\autoref{thm:rolling-gevrey-velocity} below the radius enters through $R_\infty\Lambda$, where $\Lambda$ is the weighted inverse speed in~\eqref{eq:rolling-derivative-factor}. When $\Lambda\lesssim\hder$, taking $R_\infty\leq R_0/\hder$ bounds this product. Uniform control of the estimate also requires control of the initial values, the errors and the differentiated constraint.}
\phantomsection\label{rates:use:7381}

\paragraph{Weighted energy estimates.}
We measure the five contributions to the energy of the solution on $\Mcal_t$ with the fixed volume form $d\vol_{\ehat}$. They come from the velocity, the shear, the torsion and the spatial derivatives of the exponents and of the frame, respectively. For the solution $U$ we define the \niceword{truncated Gevrey energy} by

\bel{eq:rolling-Gevrey-energy-correct}
\aligned
\mathcal E_{s,R_2|N}(t;U)
& \coloneqq \sum_i\|\vb^i\|_{G^2_{s,R_2|\Nhigh}}^2
+\sum_{i,j}\|e^{\va^i-\va^j}\vS_i{}^j\|_{G^2_{s,R_2|\Nhigh}}^2
\\
&\quad+\sum_{i,j,k}\|e^{\va^i+\va^j-\va^k-\vatot}\vT^k{}_{ij}\|_{G^2_{s,R_2|\Nhigh}}^2+\sum_i\|e^{\va^i-\vatot}\ve_i(\va)\|_{G^2_{s,R_2|\Nhigh}}^2
\\
&\quad+\sum_{i,j,k}\bigl\|e^{\va^i+\va^j-\va^k-\vatot}\ve_i(P^k_j)\bigr\|_{G^2_{s,R_2|\Nhigh}}^2,
\endaligned
\ee
For a variation $V=U'$, replace the velocity, shear, torsion, exponents and frame components being estimated by their variations, keeping the exponential weights and the differentiating fields fixed. The fixed-frame derivatives act on each entire weighted product. The norm in~\autoref{thm:commuted-energy-fixed} below also controls the undifferentiated exponent and frame variations. Its estimate therefore bounds this energy for $U^{\prime}$ once the source and the commutator remainder are controlled. Equivalently, writing $f$ for the scalar components measured by the five contributions to the energy in~\eqref{eq:rolling-Gevrey-energy-correct} with this convention for $V=U$ or $U'$, we have
\makeatletter
\bel{eq:rolling-Gevrey-energy}
 \ltx@label{eq:rolling-weighted-L2}
 \mathscr N_I(t;V)^2=\sum_f\|\ehat_I f\|_{L^2(\Mcal_t)}^2,\qquad
 \mathcal E_{s,R_2|N}(t;V)=\sum_{J=0}^N\frac{R_2^{2J}}{(J!)^{2s}}\sum_{|I|=J}\mathscr N_I(t;V)^2.
\ee
\makeatother
{The comparison of these energies at a change of reference is given in~\autoref{prop:diag-covariant-rolling} below. For successive restorations of the gravitational wall in dimension $3$, the frame bounds follow from~\autoref{cor:common-frame-restarts} below. The weaker shear estimate~\eqref{eq:restoration-shear-only} suffices to propagate the energy in the original reference.} Finite truncations give weighted Sobolev energies. The full Gevrey energy is their increasing limit. Unlike the energy estimate at order zero, the estimate after $J$ spatial differentiations includes commutator terms with a factor $J$: there are $J$ choices for a derivative to fall on a principal coefficient. The time derivative of a decreasing Gevrey radius supplies a term of the same order with favorable sign, allowing the absorption of these contributions (cf. the radius decay condition~\eqref{eq:energy-radius-cost}). When the radius decreases at a sufficient rate, the absorption is uniform in the truncation order.

A separate reason for choosing an energy radius $R_2\leq R_\infty$ is to preserve the exponential smallness of the differentiated coefficients. For derivatives of order $j\geq1$, the change of radius introduces a gain $(R_2/R_\infty)^j$. For instance, the estimate for the exponential factor $e^{\va^k-\vatot}$ in the principal part contains the factor $\exp(-\hsub+s((n-1)\deltab t\,R_2/R_\infty)^{1/s})$ rather than simply $e^{-\hsub}$ (cf. the sufficient radius ratio~\eqref{eq:energy-radius-sufficient}). A polynomially smaller energy radius suffices to preserve exponential decay in this estimate under our rate assumptions. This sufficient condition does not indicate whether such a loss of radius is intrinsic to the equations.

Let $0<\underline R\leq R_\infty$ be nonincreasing and piecewise $C^1$, with only downward jumps. For a piecewise continuous cost $\omega\geq0$ to be determined from the commutators, we define the \niceword{energy radius} by
\bel{R2-val}
 R_2(t)=\underline R(t)\exp\Big(-\int_{t_0}^t\omega(u)\,du\Big).
\ee
The pointwise bound~\eqref{std-rolling-high} stops at $\Kmax(t)$, whereas uniformity in $N$ gives~\eqref{std-rolling-en} at infinite order by monotone convergence. By~\eqref{R2-val} the energy radius has a polynomial lower bound precisely when $\log(R_0/\underline R(t))+\int_{t_0}^t\omega(u)\,du\leq C+D\log t$. We estimate these costs separately for the solution and its variation. The squared weights preserve the sign of the lateral flux. We integrate the interior energy inequality on each interval of differentiability and use the fact that a downward jump can only decrease each weighted sum.\par If $\omega(t)\leq C(2+t)^m e^{-c_0\hsub(t)}$ for some $c_0>0$ and~\eqref{eq:ibis-time-rate} holds, then $e^{-\|\omega\|_1}\underline R\leq R_2\leq\underline R$. Absorbing the commutator with the spatial fields thus costs a fixed factor. The choice of $\underline R$ depends separately on the radius available for the differentiated reference coefficients.
\phantomsection\label{rates:use:7415}
We return in~\autoref{sec:linear-higher-order-estimates} to the recovery of the new orders at $R_\infty$ when $\Kmax$ increases.

At order $J$, differentiating the squared weight contributes $2J\dot R_2/R_2\leq-2J\omega$ times that weight almost everywhere. We may take $\underline R=R_\infty$ whenever $R_\infty$ has the required regularity and monotonicity. For the solution we impose the \niceword{energy bound at order $N$}
\bel{std-rolling-en}
 \mathcal E_{s,R_2|N}(t;U)^{1/2}\leq\eps e^{\Cen a_*(t)},\qquad a_*(t)=\sup_{\Mcal_t}\vatot(t,\cdot),
\ee
uniformly in $N$. We fix $\eps>0$ independently of the order and the observation time, with an initial margin in~\eqref{std-rolling-en}.

\Needspace{4\baselineskip}
\begin{definition}\label{def:std-rolling-regime}
The \niceword{standard rolling regime} of orders $1\leq\Klow\leq\Nhigh$ in the oscillatory case consists of the fundamental rolling conditions~\eqref{std-rolling-fun}, zero-order bounds~\eqref{std-rolling-zero}, pointwise Gevrey bounds~\eqref{std-rolling-high} at truncation order $\Klow$, and the energy bound~\eqref{std-rolling-en} at order $\Nhigh$ with $\Klow\leq\Kmax(t)$, with constants uniform on the development.
\end{definition}
On a final Kasner epoch we use the integral criterion~\eqref{eq:kasner-integral} for continuation at a fixed Sobolev order. In dimensions $n\geq10$,~\autoref{thm:high-stability} below gives global control near a strictly outgoing Kasner solution without any lower bound on the wall coefficients.

\begin{table}[htbp]
\centering
\caption{Rolling parameters and norms ($\hsub=\fsub\circ\hcomp$).}
\label{tab:rolling-parameters}
\smallskip
\small
\setlength{\tabcolsep}{2pt}
\begin{tabular}{@{}ll ll ll@{}}
\toprule
\multicolumn{4}{c}{Functions and bounds}&\multicolumn{2}{c}{Constants and indices}\\
\midrule
$\fsub$ & Ridge thickness & $r(t)$ & Spatial radius~\eqref{eq:prescribed-spatial-radius} & $n$ & Spatial dimension\\
$\hcomp(t)$ & Compression rate & $R_\infty(t)$ & Pointwise Gevrey radius~\eqref{std-rolling-high} & $s$ & Gevrey order\\
$\hstop(t)$ & Wall stop rate & $R_2(t)$ & Gevrey radius for energy~\eqref{R2-val} & $\deltab$ & Velocity bound\\
$\hsub(t)$ & Subdominant rate & $\Kmax(t)$ & Max.\ pointwise order & $R_0$ & Radius constant\\
$\qnum(t)$ & Passage index & $\Xi_{\vS}(t)$ & Shear/torsion bound & $\Cen$ & Energy growth coefficient\\
$\hder(t)$ & Inverse radius factor & $\Xi_{\va}(t)$ & Exponent bound & $K$ & Pointwise truncation\\
$a_*(t)$ & Max.\ volume exponent & $\Xi_{\ve}$ & Frame bound & $N$ & Energy truncation\\
$\omega(t)$ & Additional radius decay & $\underline R(t)$ & Minorant of $R_\infty$ & $\varepsilon$ & Initial variation size\\
 & & & & $\lambda$ & Radius loss exponent\\
 & & & & $\eps$ & Energy amplitude\\
\bottomrule
\end{tabular}
\end{table}

\paragraph{Relation with the rolling bounds of \autoref{part:1}.}
At differential order $\Klow$, the pointwise sums for $\vS,\vT,\vb$ stop at $\Klow-1$, while those for $\va,P,P^{-1}$ stop at $\Klow$. The energy truncation $\Nhigh$ is independent of this distinction. When an estimate uses spatial derivatives of order $\Klow$ of the first three fields, it needs the bounds at differential order $\Klow+1$ or a separate estimate. At an exit we first use the old cutoff in~\eqref{eq:velocity-full-tail} to control the newly admitted orders.

\begin{lemma}[Comparison with the pointwise rolling bounds]\label{lem:standard-to-pointwise-rolling}
Assume the pointwise Gevrey bounds~\eqref{std-rolling-high} at order $\Klow\geq1$ and the frame bound in~\eqref{std-rolling-zero}, with $0<\deltab<1$. Then the rolling bounds at order $\Klow$~\eqref{equa-allbounds} hold at the same radius with the same $\deltab,\Xi_{\ve}$ and
\be
 \Xi_{\vS}=\max(1,\deltab\hder),\qquad \Xi_{\va}=\max(1,\deltab t).
\ee
At fixed differential order the resulting bounds grow at most polynomially whenever $R_\infty^{-1}$ does.
\end{lemma}

\begin{proof}
The summand at order $J$ bounds $R_\infty^J\|\ehat_I f\|_\infty/(J!)^s$ for every multi-index $I$ of length $J$. For $\vS,\vT,\vb$ we only need $J\leq\Klow-1$. For the two frame matrices the seminorm controls $1\leq J\leq\Klow$ since $\deltab<1\leq \Xi_{\ve}$. At order zero we use the last line of~\eqref{std-rolling-zero}. Each completed bounce increases the active height by at least $\hsub(t_0)/3$ by~\autoref{def:billiard-decomposition}. Bounded velocity thus gives $\qnum(t)\lesssim 1+t$. The inverse radius factor~\eqref{eq:inverse-radius-factor} satisfies $\hder(t)\lesssim(2+t)^2$ since $\hcomp$ and $\fsub$ have positive lower bounds on the range considered. If $R_\infty^{-1}$ grows at most polynomially, $\hsub$ has a positive power lower bound and $\Xi_{\ve}$ grows at most polynomially, both~\eqref{eq:ibis-time-rate} and~\eqref{eq:inext-admissible-rates} follow and $\Phi_2$ decays faster than any inverse power of $t$. Hence~\eqref{eq:rolling-parameter-bounds} holds at late times for each fixed normalization of $R_\infty$, by the proof of~\autoref{lem:rolling-wall-separation}.
\end{proof}

\paragraph{Spatial fluctuations and the first passages.}\label{par:spatial-fluctuation-part-two}
On the initial interval we check the radius bound in~\eqref{eq:rolling-parameter-bounds} separately to obtain the spatial fluctuation estimate~\eqref{equa-spa-flucta} on the whole ball.
The two smallness conditions for the normal dynamics~\eqref{eq:normal-passage-test} control the variation of $\mu$ and the wall potential at entry on a complete passage. We verify them on late passages in~\autoref{cor:free-velocity-derivatives} and~\autoref{prop:velocity-input} below. They are distinct from the relative normal velocity bounds~\eqref{eq:incoming-log-speed}--\eqref{eq:incoming-linear-speed} at the start of the preceding Kasner epoch. On earlier passages we use the single-wall comparison only where its hypotheses have been checked. Otherwise we retain the full evolution on the initial interval and use finite-time bounds there, as in~\autoref{prop:two-restart} below under its continuation hypotheses. On an unfinished passage we compare at the observation time without using an exit estimate.

\subsection{First variations and relative bounds on the normal velocity}

\label{subsec:linearized-variables-reference}

\paragraph{Reference development and linearized variables.}
We take first variations in the billiard-time gauge, fixing the reference frame $\ehat$, the observer and the spatial domains $\Mcal_t$.

For the reference solution $U$ of~\autoref{subsec:truncated-integral-gevrey} we write its first variation as
\be
 U'=(\vS',\vT',\va',\vb',P'),\qquad
 (P')^i_j=\ehat^{*i}(\ve'_j),\qquad (P^{-1})'=-P^{-1}P'P^{-1}.
\ee
For the norms of variations we differentiate both matrices in~\autoref{subsec:truncated-integral-gevrey}. In particular, we have
\be
 \|U'\|=\|(\vS',\vT',\va',\vb',P',(P^{-1})')\|.
\ee
For geometric calculations we express the same variation in the moving frame by writing
\be
 \xi'=P^{-1}P',\qquad \xi'^i_j=\ve^{*i}(\ve'_j), \qquad \ve'_j = \smallsum_i\xi'^i_j\ve_i.
\ee
The linearized Iwasawa constraint gives $\xi'^i_j=0$ unless $i<j$. In the billiard-time gauge the variation of the lapse satisfies
\be
\vL'=-\vL\vaptot,
\ee
and time differentiation commutes with variation, $(\del_t f)'=\del_t f'$ for any scalar field $f$.

With the pointwise rolling bounds of~\autoref{lem:standard-to-pointwise-rolling}, for $0\leq J\leq\Klow-1$ we have
\be
 \max_{|I|=J}|\ehat_I(\va^i)|\leq\Xi_{\va}R_\infty^{-J}(J!)^s,\qquad
 \max_{|I|=J}|\ehat_I(\vb^i)|\leq\deltab R_\infty^{-J}(J!)^s.
\ee
In the oscillatory regime the linearized variables are estimated using the pointwise weights with a shift of one derivative.

\par

\paragraph{Relative bounds on the normal velocity.}
The fundamental rolling conditions~\eqref{std-rolling-fun} concern the solution on each time slice. In the oscillatory regime we supplement them by a relative bound at the start of each Kasner epoch followed by a bounce. Indeed, a small change in the velocity can produce a large change in the phase of a nearly grazing bounce. Consider a Kasner epoch starting at $t_{2q}$ followed by a bounce against $A$, possibly unfinished. The constant $C_{\rm in}\geq1$ depends on the initial bounds and is uniform in the wall, passage, truncation and variation of unit initial size.

On the initial ball $\Mcal_{t_{2q}}$, assume $\inf|w_A\cdot\vb|>0$. We say that the \niceword{relative normal velocity condition} holds through order $K$, $0\leq K\leq\Kmax(t_{2q})-1$, if
\bel{eq:incoming-log-speed}
 \max_{1\leq l\leq n}
 \Big\|\frac{w_A\cdot\ehat_l(\vb)}{w_A\cdot\vb}(t_{2q})\Big\|_{G^\infty_{s,R_\infty(t_{2q})|K}}
 \leq\frac{C_{\rm in}}{R_\infty(t_{2q})}.
\ee
For each variation of unit initial size as specified below, we impose the \niceword{linearized relative normal velocity condition}
\bel{eq:incoming-linear-speed}
 \Big\|\frac{w_A\cdot\vb'}{w_A\cdot\vb}(t_{2q})\Big\|_{G^\infty_{s,R_\infty(t_{2q})|K}}
 \leq\frac{C_{\rm in}}{R_\infty(t_{2q})}.
\ee
We measure the initial variation by $\varepsilon=\|U'(t_0)\|_{G^2_{s,R_0}}+\mathcal E_{s,R_0}(t_0;U')^{1/2}$ for use in~\autoref{thm:rolling-linear-stability} below. The displayed bound corresponds to $\varepsilon=1$. For general $\varepsilon$ the right-hand side is $C_{\rm in}\varepsilon/R_\infty(t_{2q})$.

Both ratios are derivatives of $\log|w_A\cdot\vb|$, in the fixed spatial frame and with respect to the data, respectively. We identify $A$ at the entrance and evaluate the bounds at the preceding $t_{2q}$, even if the bounce is interrupted. We keep the times and wall fixed when differentiating. No test is imposed for a Kasner epoch with no subsequent entrance. The first bound concerns the solution in~\autoref{thm:rolling-existence-conditional} below. The second concerns the variations in~\autoref{thm:rolling-linear-stability} below. In~\autoref{lem:incoming-log-speed} below we compare these ratios with the relative derivatives of the frozen speed under the stated error bounds. For the family~\eqref{eq:balanced-scales}, the lower bound~\eqref{eq:uniform-entry} controls the denominator on the reference line labelled $x_*$. The two numerators involve spatial and linearized information, respectively.
\bei
\item For $4\leq n\leq9$ and the specified initial family, Step~{\bf 8} of the proof of~\autoref{thm:cusp-closure} below gives both estimates under the bound on the normalized position.
\item For $n=3$ we obtain both estimates on the intervals of~\autoref{prop:three-both-start} and~\autoref{prop:three-block-entrances} below. For later entrances the continuation and the fixed-order variation estimates use the reached-interval tests of~\autoref{prop:continuation-observed-speeds} below.
\eei
We discuss the selection of incoming data in the paragraph on relative velocities in Section~\ref{sec:selection-speeds}.

\paragraph{Pointwise and energy decompositions.}

We give the full linearized equations in~\autoref{sec:explicit-linearized}. We group their terms, and those of the nonlinear equations, according to the estimate we seek.

\bei

\item For the pointwise estimates in Sections~\ref{sec:pointwise-estimates}--\ref{sec:linearized-return-maps}, we use no wall during a Kasner epoch and only the active gravitational or symmetry wall during a bounce. We treat the remaining terms as sources, using the hierarchy of wall brackets in~\autoref{subsec:equations-dominant}.

\item For the energy estimates in~\autoref{sec:linearized-energy} and~\autoref{sec:energy}, we use all terms of highest differential order with their exponential weights (see~\autoref{subsec:equations-hyperbolic}). We express derivatives of the lapse in terms of the metric exponents.

\eei

We now state the two main results. We prove the nonlinear continuation result in~\autoref{subsec:exit-closure} and the estimates for first variations in~\autoref{subsec:variation-closure}. For the initial family of Part~III in spatial dimension $4\leq n\leq 9$,~\autoref{thm:cusp-closure} below gives a common geometric criterion for both estimates.

\subsection{Nonlinear evolution on a pointed domain}
\label{subsec:existence-statement}

\paragraph{Initial data and continuation hypotheses.}
We fix a rolling triple satisfying~\eqref{eq:basic-rate-bounds} and~\eqref{hsub-is-big}, a regular reference ball contained in the initial data neighborhood as in~\autoref{prop:frame-data} below and compatible vacuum Einstein data in the billiard-time gauge at $t_0\geq3$. We assume~\eqref{eq:rolling-strengthened} initially with $\vartheta=1/2$. The initial position and velocity are future timelike, $\inf_{\Mcal_{t_0}}\vbtot>0$ and $\max_{A\in\Acal}W_A(t_0,\cdot)<2n^2 e^{2\hstop(t_0)}$. The initial rolling bounds hold at order two, with $\Phi_{2,\mathrm{rel}}(t_0)$ sufficiently small as in~\autoref{part:1} and strict frame margins in the order-zero rolling bounds~\eqref{equa-some-bounds}. We impose the growth conditions on the rates stated in~\autoref{subsec:rolling-rates}.

On each interval $[t_0,t_{\rm f})$ with $t_{\rm f}$ finite we require the margins~\eqref{eq:rolling-strengthened} at every $x\in\Mcal_t$, uniformly in $t$ and $x$. For the observer and the balls we use the geometric conditions in the first two items of~\autoref{def:rolling-region} and the regularity assumptions of~\autoref{sec:Sobolev}, including a positive limiting radius and a uniform spacelike margin on the lateral boundary. In the nonlinear bootstrap we must improve the bootstrap bounds at order two~\eqref{equa-allbounds} up to each observation time.

We take the frame bound from the initial neighborhood as in~\autoref{prop:frame-data} below. At $t_0$ all wall heights are strictly positive and the initial Kasner condition~\eqref{eq:initial-kasner-cut} holds. We work with regular balls whose observer and radii admit a regular continuation at each finite endpoint under consideration.

\paragraph{Continuation in the billiard gauge.}
For a finite endpoint $t_{\rm f}$ we use the following bounds in the fixed frame on the pointed domain
\bel{eq:finite-geometric-test}
 \sup_{t_0\leq t<t_{\rm f}}\big\|(g,g^{-1},\ehat g,\vK)(t)\big\|_{L^\infty(\Mcal_t)}<\infty .
\ee
Here $\ehat g$ collects the first spatial derivatives of the metric components. By the reconstruction in~\autoref{sec:rolling-existence}, the rolling bounds through order two imply~\eqref{eq:finite-geometric-test} when their amplitudes and $R_\infty^{-1}$ are bounded on this interval. The margins~\eqref{eq:rolling-strengthened} concern the wall heights, coefficients and compression.

\paragraph{Initial data and ridge separation.}
For $3\leq n\leq9$ we use the prescribed balls~\eqref{eq:prescribed-spatial-radius}, the rates~\eqref{eq:single-ridge-law}--\eqref{eq:common-switching} with the wall stop rate of~\autoref{def:standard-rolling-triples} and the initial comparisons~\eqref{eq:balanced-scales}. On the initial ball we take $\va(t_0)/L$ in a fixed compact subset of the interior of the timelike chamber, $|C_A(t_0)|\geq c_0>0$ for every wall and $\|(\vS,\vT,L^{-1}\va,\vb,P-\Id,P^{-1}-\Id)(t_0)\|_{G^\infty_{s,R_0}}\leq C_0$, with fixed reference geometry. We fix the comparison constants, $R_0,C_0,c_0$ and $0<\deltab<1$ independently of $L$. We choose $c_{\rm comp}>0$ sufficiently small, then $\delta>0$ sufficiently small as in~\eqref{eq:position-exponents} for $4\leq n\leq9$ or as in~\autoref{sec:three-bootstrap} for $n=3$. We fix the thickness before taking $L$ large. We construct such data in~\autoref{cor:common-start} below. The construction of its vacuum center for $n=3$ uses~\autoref{prop:three-start} below. In the other dimensions it uses~\autoref{prop:balanced-initial} below.

The depth of a cusp excursion is measured by the total component $\va_{\rm tot}^{\text{unit}}=\vatot/\rho$ of the unit timelike vector $\va^{\text{unit}}=\va/\rho$. We first determine how much separation from the ridges suffices to control this quantity. The argument applies also in dimension 3.

\begin{lemma}[Normalized position from ridge separation]\label{lem:position-growth}
Let $3\leq n\leq9$, $y=\vatot>0$ and $\rho^2=-G(\va,\va)$. Under the nonnegative wall heights and ridge inequality of~\eqref{eq:rolling-geometry}, one has $\rho^2\geq c_n y\fsub(y)$ with $c_n>0$ depending only on $n$. In particular, for $0<\delta<1/2$ one obtains the \niceword{bound on the normalized position}
\bel{eq:position-growth}
 \va_{\rm tot}^{\text{unit}}\leq \rho^{2\delta},\qquad \va^{\text{unit}}=\va/\rho,
\ee
whenever $c_n\fsub(y)\geq y^{(1-2\delta)/(1+2\delta)}$. The power is optimal for a uniform implication from these geometric inequalities alone.
\end{lemma}
The sufficient condition for~\eqref{eq:position-growth} concerns the thickness at the actual position. The square-root thickness gives only the exponent $1/3$ in the bound in terms of $\rho$.
\phantomsection\label{rates:use:7750}
\begin{proof}
\noindent{\bf 1.} Write $z_A=w_A\cdot\va$ and choose $I$ maximizing $z_I$. Since $\va=\sum_A z_Aw^A$ and all the edge vectors have positive total component, $z_I\asymp_n y$. By~\autoref{lem:edge-basis} and the proof of~\autoref{prop:chamber-future}, these vectors are future causal and distinct edges have strictly negative pairing. Choose two distinct indices $J,K$ different from $I$. Keeping only the corresponding cross terms gives
\be
 \rho^2=\sum_{A,B}(-G(w^A,w^B))z_Az_B
 \gtrsim_n z_I(z_J+z_K)\gtrsim_n y\fsub(y).
\ee
One may take $c_n=4\min_{A\ne B}(-G(w^A,w^B))/\sum_A(w^A)_{\rm tot}$. Now~\eqref{eq:position-growth} is equivalent to $\rho^2\geq y^{2/(1+2\delta)}$.

\vskip.2cm
\noindent{\bf 2.} Conversely, take $z_A=\fsub(y)$ for $A\ne n$ and choose $z_n$ so that $\vatot=y$. Since $w^n$ is null with total component one and $\sum_A(w^A)_{\rm tot}<2n$, the admissibility bound $\fsub(y)<y/(4n^2)$ gives $z_n\geq\fsub(y)$ for large $y$. These positions satisfy all the ridge inequalities and $\rho^2\lesssim_n y\fsub(y)$, since the term in $z_n^2$ vanishes. Thus a uniform bound~\eqref{eq:position-growth} requires $\fsub(y)\gtrsim_n y^{(1-2\delta)/(1+2\delta)}$. This tests the geometry alone, without imposing the evolution equations.

\vskip.2cm
\noindent{\bf 3.} At the critical power one can check the constant exactly. For fixed large $y$ put $m=\fsub(y)$. Start with all heights equal to $m$, or with one zero and the others equal to $2m$. In each case increase a single nonzero height to enforce $\sum_A(w^A)_{\rm tot}z_A=y$, trying every choice. It suffices and is necessary to check $\rho^2\geq y^{2/(1+2\delta)}$ on this finite list. Indeed $\rho^2=y^2-|\va|^2$ is concave on the slice. When all heights are at least $m$ the feasible set is a simplex. Otherwise fix the smallest height $u\in[0,m]$. The others are at least $2m-u$ and form a simplex whose vertices depend affinely on $u$. Both endpoint slices are feasible by admissibility, so concavity reduces the test to $u=0,m$.
\end{proof}

\paragraph{Choice of ridge thickness.}
For every fixed $\delta>0$,~\eqref{eq:position-growth} follows for all sufficiently large $y$ if $\fsub(y)\gtrsim y/(\log y)^p$ with fixed $p>0$. This applies to~\eqref{eq:rates-logarithmic} with $p=\beta$. Indeed $\va_{\rm tot}^{\text{unit}}\lesssim(\log y)^{p/2}$. More generally, the necessary and sufficient asymptotic condition for this implication for \emph{every} $\delta>0$, with a threshold depending on $\delta$, is $\log\fsub(y)/\log y\to1$. Necessity follows from Step~2 and admissibility, and sufficiency from Step~1 with a strictly larger power than the one required for the chosen $\delta$.

For a power $\fsub(y)\asymp y^\gamma$, $0<\gamma<1$, we combine the radial comparisons $\rho^2\asymp 2+t$ and $Y\asymp1$ with~\eqref{eq:geometric-ridge-bounds} and $Y\leq2y\vbtot$ to obtain
\be
 y\lesssim (2+t)^{1/(1+\gamma)},\qquad
 t\vbtot\gtrsim (2+t)^{\gamma/(1+\gamma)}\qquad(t\geq1).
\ee
This explains the exponent $1/3$ for the square-root thickness in~\eqref{eq:rates-ridge}. The compression obtained from the evolution can be stronger than the lower bound used in~\eqref{eq:common-switching}.

\paragraph{Application to the two theorems.}
We choose the thickness in~\eqref{eq:single-ridge-law} so that the ridge inequality itself implies~\eqref{eq:position-growth}. After fixing $\delta$ in~\eqref{eq:position-exponents}, we take
\bel{eq:strong-ridge-position}
 \frac{1-2\delta}{1+2\delta}<\gamma<1
 \qquad\text{or the logarithmic thickness with any fixed }\beta>0 .
\ee
\bei
\item \emph{Power law.} The strict lower bound on $\gamma$ absorbs the constant in~\autoref{lem:position-growth}, since $\vatot\geq\hcomp(t_0)\to\infty$ uniformly as $L\to\infty$.
\item \emph{Logarithmic law.} For each fixed $\beta>0$ the logarithmic loss in~\autoref{lem:position-growth} is absorbed by the positive power of $\rho$ in~\eqref{eq:position-growth}.
\eei
Both choices are $o(y)$ and leave a strict initial margin. We use the same $\fsub$ in the ridge and wall conditions throughout the development. For the square-root thickness the geometric bound alone gives only $\va_{\rm tot}^{\text{unit}}\lesssim\rho^{1/3}$, whereas~\eqref{eq:position-exponents} requires $2\delta<1/6$. We retain the result for that choice when~\eqref{eq:position-growth} is checked separately.

For the family used in Parts~\ref{part:3} and~\ref{part:4} we choose $L$ sufficiently large once, at the initial slice. We prescribe the bounds on derivatives there and argue up to their first possible failure while the rolling margins hold on the regular balls and their lateral boundary remains uniformly spacelike. Between exits we improve the bootstrap bounds at the current cutoff. At an exit we first use the old cutoff to estimate the energy and then recover the additional orders on the same ball. Thus a change of cutoff cannot itself end the development. The geometric margins must still be checked along the development.
\begin{theorem}[Existence and continuation under the rolling conditions]\label{thm:rolling-existence-conditional}
\label{thm:rolling-nonlinear-stability}
Let $3\leq n\leq9$. For compatible vacuum data satisfying the initial rolling and Kasner conditions above on a neighborhood of the initial ball, with frame and data of Gevrey order $1<s<2$, one has a local pointed solution $U=(\vS,\vT,\va,\vb,P)$ in the billiard gauge.
\bei
\item At a finite endpoint where the observer and balls extend regularly, the limiting radius is positive, the lateral boundary remains uniformly spacelike and the rolling margins~\eqref{eq:rolling-strengthened} hold, the geometric solution extends past $t_{\rm f}$ if~\eqref{eq:finite-geometric-test} holds. Its Gevrey radius stays uniformly positive up to $t_{\rm f}$.
\item For $4\leq n\leq9$ consider the oscillatory regime with the initial family and rates specified before~\autoref{lem:position-growth}. Impose the conditions of~\autoref{subsec:existence-statement} on the observer, the radii of the balls and their spacelike lateral boundary, the rolling margins~\eqref{eq:rolling-strengthened} and either the choice of thickness~\eqref{eq:strong-ridge-position} or the position bound~\eqref{eq:position-growth} throughout the interval. Then one has the pointwise estimates~\eqref{std-rolling-high} through $\Kmax(t)$ and the energy estimate~\eqref{std-rolling-en} at all orders, {at $R_\infty=(2+t)^{-D_0}$ and $R_2=c_2 R_\infty$, with $D_0$ and $0<c_2\leq1$ as in~\autoref{thm:cusp-closure} below}. In~\eqref{std-rolling-zero} only the first line changes during a bounce, with bound $C(\qnum(t)+\sqrt{2+t})$.
\item {\emph{Dimension $3$.} Take the prepared initial family and the observer and balls of the preceding assertion, with logarithmic ridge thickness~\eqref{eq:single-ridge-law}, $\beta>2$, switching levels~\eqref{eq:common-switching} and frozen cutoff~\eqref{eq:smaller-frozen-order}. Keep the compression, height and separation inequalities of~\eqref{eq:rolling-strengthened} in the original reference. Use its wall alternative or restore the three coefficient margins on the ball at the preceding free cut as in~\autoref{prop:rescaled-free-margin} below. At each entrance test~\eqref{eq:observed-speed-profile} in the original reference before evolving through that passage.

As long as the geometric and wall coefficient margins hold and~\eqref{eq:observed-speed-profile} holds at each entrance reached, including on an interval ending during a bounce, the energy estimate~\eqref{std-rolling-en} holds uniformly in $N$. Use $R_\infty(t)=z(t)=(2+t)^{-D_0}$ and $R_2(t)=c_2z(t)$ as in~\autoref{subsec:three-quadratic}, with the restriction on $c_2$ in~\autoref{thm:cusp-closure} below. At a finite endpoint with the prescribed domain margins one has~\eqref{eq:finite-geometric-test} and a positive Gevrey radius. At the first entrance where~\eqref{eq:observed-speed-profile} no longer holds, the estimates extend to the left trace only.

Without restorations one has~\eqref{std-rolling-high} with the common amplitude $\Xi_{\vS}=\deltab\hder$ for shear and torsion and the frame bounds of~\eqref{std-rolling-zero} and~\eqref{std-rolling-high}. The separate zeroth-order targets for shear and torsion are not asserted. For $k,g\ge1$ only the shear estimate changes, as in~\eqref{eq:restoration-shear-only}. For arbitrary positive factors use~\eqref{eq:both-diagonal-frame}--\eqref{eq:both-diagonal-amplitudes} instead. Even when $k<1$, the uniform frame bounds and~\eqref{eq:restoration-shear-only} hold on every prefix on which the choices of $g$ preceding~\eqref{eq:restoration-backward-size} are admissible and used, and $\Lambda_j^+\le(2+l_j)^{1/2+\epsilon}$ at each admitted entrance, with $0<\epsilon<1/9$ and $\Lambda_j^+$ as in~\eqref{eq:both-diagonal-log}. This last sufficient test is used only for the improvement.}
\item For a general oscillatory development in spatial dimension $3\leq n\leq 9$, under the same assumptions on the observer and balls and the rolling margins~\eqref{eq:rolling-strengthened}, fix the targets of~\autoref{subsec:normalized-estimates} with strict initial margins. Assume the relative normal velocity bound~\eqref{eq:incoming-log-speed} through $\Kmax(t_{2q})-1$ at each Kasner start followed by a bounce. For $n=3$ one may use the relaxed zeroth-order targets~\eqref{eq:three-zero-target}. If the bootstrap bounds imply both tests of~\autoref{subsec:common-bootstrap} uniformly in the truncation and the endpoint, one obtains the pointwise, energy and low-order estimates with these targets. In both oscillatory cases~\eqref{eq:finite-geometric-test} holds at every finite endpoint.
\item On a final Kasner epoch, let $(g,\vK)$ at $t_K$ belong to $H^{N+1}\times H^N$, $N>n/2+3$. Under the same assumptions on the observer and balls and the rolling margins~\eqref{eq:rolling-strengthened}, the solution extends past $t_{\rm f}$ in these spaces if the integral of the velocity, shear and first spatial derivatives of the exponents and frame in~\eqref{eq:kasner-integral} is finite. In particular the geometric bound~\eqref{eq:finite-geometric-test} from $t_K$ suffices.
\eei
\end{theorem}
If the continuation hypotheses hold at every finite endpoint, including strict margins for restarting the rolling regime, the development exists for all future times. The singular behavior of the observer then follows under the additional hypotheses of~\autoref{thm:rolling-inextendibility}.

\subsection{Linear stability on the reference development}
\label{subsec:stability-statement}

\paragraph{Hypotheses on the reference development.}
Using the first variations of~\autoref{subsec:linearized-variables-reference}, we take $U$ to be the reference solution on a pointed rolling development over $[t_0,\tmax)$ in the billiard-time gauge with reference geometry as in~\autoref{sec:Sobolev}. We assume the rolling conditions at order $2$ and the initial squeezing hypotheses of~\autoref{subsec:existence-statement}, with the relative error factor~\eqref{eq:relative-wall-factor} uniformly small as in~\autoref{prop:basic-bounds-integrable}.

\emph{General oscillatory reference.} For the full Gevrey assertion below we take $1<s<2$ and $R_0>0$, with an $s$-Gevrey reference frame. We assume the growth conditions on the rates in~\autoref{subsec:rolling-rates} and the zero-order bounds~\eqref{std-rolling-zero}. In dimension $n=3$ the general Gevrey variation criterion with the reference targets~\eqref{eq:three-zero-target} is discussed in~\autoref{subsec:three-continuation}. The weaker fixed-order assertion below uses the reference constructed by the dimension $3$ criterion in~\autoref{thm:rolling-existence-conditional} and the hypotheses of~\autoref{prop:three-uniform-variation} below in place of these general reference assumptions. We assume the low-order bounds of~\autoref{cor:linear-energy-uniform} below, in particular polynomial growth of $\Phi_{2,0}$. For the frame and the polynomial bounds on the wall coefficients we use the hypotheses of Propositions~\ref{prop:frame-data} and~\ref{prop:ann-radial} below, respectively. We choose $R_0$ smaller than the initial Gevrey radius. With the hyperboloidal radius $\rho=(-G(\va,\va))^{1/2}\geq1$ and the unit timelike direction $\va^{\text{unit}}\coloneqq\va/\rho$, we assume the following bounds uniformly along the reference normal flow lines. For some $m\geq1$ and $\delta>0$, the time $1+t-t_0$, the rolling parameters used in the reflection estimates (including $e^{\hstop}$), and $|\va^{\text{unit}}|$ are $\Obig((1+ \rho)^m)$, while $\hsub\gtrsim\rho^\delta$ and $\rho(t_{2j+2})\lesssim\rho(t_{2j+1})^m$ on each complete passage. These are the radial passage hypotheses used in~\autoref{cor:linear-radial-complete} below. For some $C_0\geq1$, we assume the pointwise Gevrey bounds~\eqref{std-rolling-high} in the fixed frame and in the moving frame at a nonincreasing radius $R_{\infty,0}(t)$ with polynomially bounded inverse and with constant $C_0$. We also assume the \niceword{reference energy bound}
\bel{eq:linear-ref-input}
 \mathcal E_{s,R_{{\rm en},0}|N}(t;U)^{1/2}\leq C_0 e^{C_0 a_*(t)},\qquad R_{{\rm en},0}(t)\geq C_0^{-1}e^{-C_0 a_*(t)}.
\ee
This exponential radius is sufficient for a prescribed reference. For the solutions constructed in~\autoref{thm:cusp-closure} below we use the larger radius obtained from~\eqref{eq:five-energy}. The pointwise assumptions extend through $\Kmax(t)$ and the energy assumption holds uniformly in $N$.
The lower power bound for $\hsub$ implies in particular $\int_{t_0}^{+ \infty}(2+t)^{2s}e^{-4\hsub(t)}\,dt<+ \infty$. We use the initial size $\varepsilon$ defined in~\autoref{subsec:linearized-variables-reference}.

\emph{Final Kasner epoch.} Suppose instead that the reference development satisfies the finite-order hypotheses of~\autoref{thm:rolling-existence-conditional} on a final Kasner epoch starting at $t_K$. For $N$ sufficiently large, measure the initial variation at $t_K$ in $H^{N-1}$ for the variables of differential order one and in $H^N$ for the variables of order zero, including $P'$ and $(P^{-1})'$, in the fixed reference frame. Denote the sum of these initial norms by $\varepsilon_N$.

\paragraph{Linear stability in the oscillatory and final Kasner regimes.}
\begin{theorem}[Linear stability of pointed rolling developments]\label{thm:rolling-linear-stability}
Let $3\leq n\leq9$ and let $U'=(\vS',\vT',\va',\vb',P')$ solve the linearized vacuum equations and constraints with compatible data on a pointed rolling development in the billiard gauge, with the domain and gauge fixed as in~\autoref{subsec:linearized-variables-reference}.
\bei
\item \emph{Gevrey estimates.} Let $1<s<2$ and take a variation of finite initial size $\varepsilon$ as in~\autoref{subsec:linearized-variables-reference}. For $4\leq n\leq9$ one may take the reference solution of~\autoref{thm:cusp-closure} below for the initial family and rates specified before~\autoref{lem:position-growth} under the assumptions of~\autoref{subsec:existence-statement} on the observer, the radii of the balls and their spacelike lateral boundary, the rolling margins~\eqref{eq:rolling-strengthened} and either the choice of thickness~\eqref{eq:strong-ridge-position} or the position bound~\eqref{eq:position-growth} throughout the interval.

Alternatively, in spatial dimension $3\leq n\leq 9$, let the oscillatory reference satisfy the hypotheses above, including~\eqref{std-rolling-high} and~\eqref{eq:linear-ref-input}. Assume the uniform tests of~\autoref{subsec:variation-closure} and the relative velocity bounds~\eqref{eq:incoming-log-speed}--\eqref{eq:incoming-linear-speed} through $\Kmax(t_{2q})-1$ at each Kasner start followed by a bounce. The incoming radii are fixed before estimating the variation.

In either case the estimates give a nonincreasing radius $R_\infty$ and a loss factor $\mathcal L_{\rm var}(t)\geq1$, both measured by the following bounds. For $1\leq\Klow$ with $\Klow+1\leq\Kmax(t)$, one has in the fixed frame
\be
\aligned
 &\max\Bigl(\frac{\|\vS',\vT'\|_{G^\infty_{s,R_\infty|\Klow-1}}}{\hder(t)},
 \|\vb'\|_{G^\infty_{s,R_\infty|\Klow-1}},
 \frac{\|\va'\|_{G^\infty_{s,R_\infty|\Klow}}}{t},
 \|P',(P^{-1})'\|_{G^\infty_{s,R_\infty|\Klow}}\Bigr)\\
 &\leq C\varepsilon\deltab\,\mathcal L_{\rm var}(t)\hder(t),\qquad
 \frac{R_0}{R_\infty(t)\hder(t)}\leq \mathcal L_{\rm var}(t)\leq C(2+t)^\lambda .
\endaligned
\ee
For the reference family of~\autoref{thm:cusp-closure} below, one has
\bel{eq:ibis-polynomial-variation}
 \sup_{N\geq0}\mathcal E_{s,R_2(t)|N}(t;U')^{1/2}
 \leq C\varepsilon e^{C_1 a_*(t)} .
\ee
{For the prepared family one can take $R_2(t)=c_2 R_\infty(t)$ with $R_\infty(t)=c(2+t)^{-D-1}/4$ as in the second assertion of~\autoref{thm:cusp-closure} below. In particular $R_2$ is nonincreasing and satisfies~\eqref{R2-val}. The constants $c,c_2,D,C_1$ are independent of time and truncation order.} The same energy estimate holds under the reference and initial hypotheses of~\autoref{prop:linear-polynomial-impulses} below.

For a general reference with only the energy control~\eqref{eq:linear-ref-input}, the bound available for the variation is the following. For every $N\geq0$, including $N=+\infty$, one has
\bel{eq:ibis-general-variation}
 \mathcal E_{s,R_{\rm en}|N}(t;U')^{1/2}\leq C\varepsilon e^{2Ca_*(t)},\qquad R_{\rm en}(t)=C^{-1}e^{-Ca_*(t)}.
\ee
One may take $R_{\rm en}\leq R_\infty$. The upper bound on $\mathcal L_{\rm var}$ quantifies the loss obtained in the proof. The constants $C\geq1$ and $\lambda\geq0$ depend only on the bounds in the tests, the quantitative reference bounds, the initial domain geometry, $s$ and $R_0$, uniformly in time and truncation order. For the family of~\autoref{thm:cusp-closure} below the constants for the variation may also depend on $L$.
\item \emph{Fixed spatial orders in dimension $3$.} On the reference development of the dimension $3$ criterion in~\autoref{thm:rolling-existence-conditional}, {with the bounds of~\autoref{prop:energy-through-restorations} or~\autoref{cor:both-diagonal} below and the changes of reference fixed under variation,} take compatible linearized data with $\|U'(t_0)\|_{G^\infty_{s,R_0/2}}\leq1$, including the inverse frame. On the reached intervals, for every fixed $k\geq0$ one has
\be\label{eq:three-fixed-order-statement}
 \|\ehat^k U'(t)\|_{L^\infty(\Mcal_t)}
 \leq C_k\exp\big(C_k(\log t)^{2+\beta/2}\big).
\ee
The constants are independent of $L$, of the number of passages and of the observation endpoint, under the uniform initial bounds above. For an arbitrary initial norm one obtains the corresponding bound by homogeneity. {For growing spatial orders use the weighted sum~\eqref{eq:three-variation-reached-sum} at the smaller radius $z_1$ of~\eqref{eq:three-var-energy-all}. The free velocity estimates are given in~\autoref{prop:three-uniform-variation} below.} This fixed-order estimate does not require the polynomial Gevrey stability test~\eqref{eq:three-weak-var}.
\item \emph{Sobolev estimates.} Under the final Kasner hypotheses above and the integral bound~\eqref{eq:kasner-integral} from $t_K$, on each finite interval $[t_K,t_{\rm f}]$ of the final Kasner epoch, the sum of the $H^{N-1}$ and $H^N$ norms specified above is bounded by $C_{N,t_{\rm f}}\varepsilon_N$, with $C_{N,t_{\rm f}}$ depending also on the finite-order reference bounds and domain geometry.
\eei
In all cases $\vL'/\vL=-\vaptot$.
\end{theorem}
For a general oscillatory reference,~\autoref{prop:variation-exponential} below gives the energy estimate~\eqref{eq:ibis-general-variation} without the tests on the variation at the selected times. If the moving frame coefficients have uniformly bounded truncated norms at $R_\infty$, the pointwise estimate holds in that frame at a fixed fraction of this radius by~\eqref{eq:frame-derivative-conversion}.
To see the effect of the radius, let $F_J^2=\sum_{|I|=J}\mathscr N_I(t;U')^2$ in~\eqref{eq:rolling-weighted-L2}, with the derivatives acting on the entire weighted products. Keeping the term of order $J\leq N$ gives, the following estimates
\be
\begin{aligned}
 F_J&\leq C\varepsilon(J!)^s R_2(t)^{-J}e^{C_1a_*(t)}
 &&\text{by~\eqref{eq:ibis-polynomial-variation}},\\
 F_J&\leq C^{J+1}\varepsilon(J!)^s e^{(J+2)C a_*(t)}
 &&\text{by~\eqref{eq:ibis-general-variation}} .
\end{aligned}
\ee
Only in the first estimate is the coefficient of $a_*$ independent of $J$ after removal of the Gevrey weight. We determine $R_2$ in Step~1 of~\autoref{prop:linear-polynomial-impulses} below from the available reference energy and the cost of the spatial commutators.

\section{Energy estimate for the linearized Einstein equations}
\label{sec:linearized-energy}

\subsection{The order-zero energy estimate}
\label{subsec:linear-energy-statements}

\paragraph{Reference development and first variations.}
We estimate a first variation $(\vS',\vT',\va',\vb',\ve')$ about a pointed rolling development, allowing sources in both evolution equations and a defect in the linearized momentum constraint. At order zero we do not differentiate the symmetric system in space (see~\eqref{eq:energy-array} below). The modified spatial gradient of $g'$ already contains first spatial derivatives of $\va'$ and $\ve'$. We commute the system with the fixed frame in~\autoref{sec:energy}. We fix a pointed rolling development in the billiard-time gauge, in which the lapse is $\vL=\hache=e^{-\vatot}$. The frame $\ehat$, the volume form $d\vol_{\ehat}$, and the domains $\Mcal_t$ are fixed before we consider the infinitesimal variations of a solution (cf.~\autoref{subsec:linearized-variables-reference}). Primes denote first variations with respect to a parameter. We assume that the reference solution satisfies the hypotheses of~\autoref{prop:basic-bounds-timelike}. With the spatial supremum $M$ defined in~\eqref{eq:dominant-bracket-supremum}, we impose the following \niceword{relative error bound at order two} for some $C_0>0$.
\bel{eq:energy-scale-small}
 \Phi_{2,0}(1+M)^{4n}e^{-\hsub}\leq C_0\big(\inf_{\Mcal_t}\vbtot\big)^2,\qquad
 M(t)=\sup_{x\in\Mcal_t}\max_{A\in\Acal} e^{-2w_A\cdot\va(t,x)}.
\ee
Here $\Phi_{1,0}=\Xi_{\ve}(\Xi_{\va}+\Xi_{\ve})/R_\infty+\Xi_{\vS}$ and $\Phi_{2,0}=2^s\Phi_{1,0}^2$ by~\eqref{equa-Phione}--\eqref{equa-Phitwo}. We measure the errors relative to $\vbtot^2$ on the whole slice. For the rates~\eqref{eq:rates-ridge} it suffices to bound the left-hand side by a constant times $(\hcomp/t)^2$ for $t\geq t_0\geq3$. The energy estimate uses only the reference bounds of differential order two in~\autoref{def:pointwise-rolling-regime}, involving at most two spatial derivatives of the exponents and the frame and one of the velocities, shears and torsions.

\paragraph{Symmetric variables and energy.}
We take contractions and spatial covariant derivatives with respect to the reference metric $g$. We denote the variations of the metric and second fundamental form by $g'$ and $\vK'$. We define the \niceword{divergence-trace correction} $Z$ and the \niceword{modified spatial gradient} $F$ of $g'$ by
\bel{eq:modified-spatial-gradient}
 Z_j\coloneqq\hache(\nabla^i g'_{ij}-\nabla_j\Tr_g g'),\qquad
 F_{kij}\coloneqq\frac12\hache\nabla_k g'_{ij}-g_{k(i}Z_{j)}.
\ee
Parentheses denote symmetrization with weight one half.

For a covariant tensor $T$, write $[T]$ for its scaled components $e^{\sum_\ell\va^{i_\ell}}T(\ve_{i_1},\ldots,\ve_{i_q})$, so that $|[T]|=|T|_g$. Write $p_k=e^{\va^k-\vatot}$, so that $X_k=p_k\ve_k$. With $\vbtot=\hache\Tr_g\vK$, set
\be
 Y\coloneqq\big(\vbtot[g'],[\hache\vK'],[F]\big).
\ee
In the proof of~\autoref{prop:linear-energy-pointed} below we use the evolution of $Y$. In~\autoref{lem:linear-energy-symmetric} below we derive the symmetric system
\bel{eq:energy-array}
 \del_t Y+\sum_k A^k X_kY=B Y+S,\qquad
 A^k(u,p,f)\coloneqq(0,f_{kij},\delta_{\ell k}p_{ij}).
\ee
The three blocks have indices $ij,ij,\ell ij$, respectively. The constant symmetric matrices $A^k$ have operator norm one and couple $[\hache\vK']$ to $[F]$. The matrix $B$ depends only on the reference solution. We include all prescribed terms in $S$.

We define the \niceword{linearized energy density} and the corresponding energy by
\bel{eq:linear-density}
 |Y|^2=\vbtot^2|g'|_g^2+e^{-2\vatot}|\vK'|_g^2+|F|_g^2,\qquad
 \mathcal E_{\rm lin}(t)\coloneqq\int_{\Mcal_t}|Y|^2\,d\vol_{\ehat}.
\ee
The choice of weights in the last two terms is inspired by the nonlinear energy density~\eqref{nonlinear-energy-density} in Appendix~\ref{sec:nonlinear-energy}. For the linearized system we use the modified spatial gradient $F$ to account for the divergence-trace correction. The weight $\vbtot^2$ keeps $[g']$ on the kinetic scale even as $\vbtot$ tends to zero.

\paragraph{Growth coefficient and main estimate.}
We write $d=(d_1,\ldots,d_n)$ with $d_k=\operatorname{div}_{d\vol_{\ehat}} X_k$ and set $\beta(t)=\sup_{\Mcal_t}\vbtot$. On the reference development we define
\bel{Cen-value}
 H=\frac12\Big(B+B^{\mathsf T}+\sum_k d_k A^k\Big),\qquad
 C_{\rm lin}=\sup_{t,x}\frac{\max(0,\lambda_{\max}(H))}{\vbtot}\leq\Cen.
\ee
In~\autoref{sec:linear-objectives} we choose $\Cen$ to dominate $C_{\rm lin}$ uniformly over the intervals under consideration. Combining the \niceword{bound by sums of absolute values at fixed first index} and the \niceword{operator norm bound} for $C_{\rm lin}$, we obtain
\bel{eq:linear-growth-bounds}
 C_{\rm lin}\leq\sup_{t,x}\frac{1}{\vbtot}\min\Big(
 \max_i\big(H_{ii}+\sum_{j\ne i}|H_{ij}|\big)_+,\ \|B\|_{\rm op}+\frac12|d|\Big).
\ee

\begin{theorem}[Energy estimate for a first variation]\label{prop:linear-energy-pointed}
Let $n\geq3$ and fix a pointed rolling development in the billiard-time gauge. Assume the rolling conditions of~\autoref{def:pointwise-rolling-regime} at order two, including~\eqref{equa-allbounds} (pointwise bounds on derivatives), except possibly for the nonnegativity of the wall heights. Assume also the initial conditions of~\autoref{prop:basic-bounds-timelike} (future timelike position and velocity, bounds on the wall potentials), $\sup_t\Phi_{2,\mathrm{rel}}(t)<1$ (relative error factor~\eqref{eq:relative-wall-factor}) and the relative error bound at order two~\eqref{eq:energy-scale-small} (subdominant terms relative to $\vbtot^2$). Let $(g',\vK')$ solve the linearized ADM evolution equations with sources $S_g,S_{\vK}$. The source $S$ in~\eqref{eq:energy-array} includes these terms and the defect $S_J$ in the linearized momentum constraint (see~\eqref{eq:energy-source-array} below). Then, for $t_0\leq{\underline t}\leq {\overline t}$ in the development, one has
\bel{linear-energy-boundary-estimate}
 \mathcal E_{\rm lin}({\overline t})^{1/2}\leq
 e^{C_{\rm lin}\int_{\underline t}^{\overline t}\beta(u)\,du}\mathcal E_{\rm lin}({\underline t})^{1/2}
 +\int_{\underline t}^{\overline t} e^{C_{\rm lin}\int_v^{\overline t}\beta(u)\,du}\|S(v)\|_{L^2(\Mcal_v)}\,dv.
\ee
\end{theorem}

After deriving the linearized identities, we prove~\autoref{prop:linear-energy-pointed} in~\autoref{subsec:energy-flux-proof}. The flux through the spacelike lateral boundary has favorable sign and is dropped in~\eqref{linear-energy-boundary-estimate}. We apply the energy identity to the commuted equations in~\autoref{subsec:energy-fixed-frame}.

Under~\eqref{eq:energy-scale-small}, the coefficient estimates of~\autoref{lem:energy-scale} below and the operator norm bound in~\eqref{eq:linear-growth-bounds} then give $C_{\rm lin}\leq C(n,C_0)$. In the proof of~\autoref{cor:linear-energy-uniform} below we compare the integral of the spatial supremum $\beta$ in~\eqref{linear-energy-boundary-estimate} with the volume exponent.

If all wall heights are nonnegative, then $M\leq1$. More generally, the persistent wall bound~\eqref{eq:rolling-wall-bound} and the bound on $\hstop$ in~\eqref{eq:basic-rate-bounds} give at most polynomial growth of $M$. If $\Phi_{2,0}$ also grows at most polynomially and $\hsub(t)\geq c(1+t)^\eta$ for some $c,\eta>0$, then $C_0=1$ suffices in~\eqref{eq:energy-scale-small} at late times, by the inverse velocity estimate following~\eqref{eq:rates-ridge} for a positive initial lower bound. We can increase $C_0$ to cover the initial compact interval.

\subsection{First variations and propagation of the Einstein constraints}
\label{sec:constraint-propagation}

\paragraph{Metric and second fundamental form in the billiard-time gauge.}
We express the first variations in the moving \STabLe{} frame and derive the linearized constraints. We differentiate a family of fields through the reference solution of~\autoref{prop:linear-energy-pointed} at fixed $(t,x)$. Only the reference fields need satisfy the vacuum equations. We keep the billiard-time gauge~\eqref{billiard-time-gauge} throughout the family, so $g'$ determines $\vL'=\hache'$. By~\eqref{gK-expr}, the zeroth-order term of~\eqref{eq:linear-density} satisfies
\be
 \hache^2(\Tr_g\vK)^2|g'|_g^2=\vbtot^2|g'|_g^2.
\ee
Recovering $|g'|_g$ from this term costs at most $(\inf_{\Mcal_t}\vbtot)^{-1}$ in the energy norm.

Varying the trace of $\vK$ and the volume ratio $\hache$, we obtain
\be
 (\Tr_g\vK)'= \Tr_g(\vK')-\langle \vK,g'\rangle_g,
 \qquad \frac{\hache'}{\hache}= \frac12 \Tr_g g'=-\vaptot.
\ee
The linearized Iwasawa constraint gives $\ve'_j=\sum_{i<j}\xi'^i_j\ve_i$. Differentiating $g(\ve_i,\ve_j)=e^{-2\va^i}\delta_{ij}$ and including the variations of both arguments, we obtain
\bse
\be
 g'(\ve_i,\ve_i)=-2e^{-2\va^i}\va'^i,\qquad g'(\ve_i,\ve_j)=-e^{-2\va^i}\xi'^i_j,\quad i<j.
\ee
Since the inverse metric is diagonal in this frame, contraction gives
\be
 |g'|_g^2=4\sum_i(\va'^i)^2+2\sum_{i<j}e^{2(\va^j-\va^i)}(\xi'^i_j)^2.
\ee
\ese
In particular, the zeroth-order energy weights the off-diagonal frame variations by the inverses of the corresponding symmetry wall brackets, in addition to the common factor $\vbtot^2$. For the second fundamental form,~\eqref{gK-expr} gives
\be
 \hache\vK(\ve_i,\ve_i)=e^{-2\va^i}\vb^i,\qquad
 \hache\vK(\ve_i,\ve_j)=\frac12 e^{-2\va^j}\vS_i{}^j,\quad i<j.
\ee
Using $\hache'/\hache=-\vaptot$ and varying both frame vectors, we obtain the following identities, with $i<j$ in the second
\be
\aligned
 \hache\vK'(\ve_i,\ve_i)&=e^{-2\va^i}\big(\vb'^i+(\vaptot-2\va'^i)\vb^i\big)-2\hache\vK(\ve'_i,\ve_i), \\
 \hache\vK'(\ve_i,\ve_j)&=\frac12 e^{-2\va^j}\big(\vS'_i{}^j+(\vaptot-2\va'^j)\vS_i{}^j\big)-\hache\big(\vK(\ve'_i,\ve_j)+\vK(\ve_i,\ve'_j)\big).
\endaligned
\ee
In the kinetic energy we replace the components of $\hache\vK'$ by the variations of the velocities and shears. The zeroth-order term in~\eqref{eq:linear-density} controls the square of the resulting error.

\begin{lemma}[Comparison of the kinetic terms in the linearized energy]\label{lem:linear-kinetic-comparison}
For a variation satisfying the linearized Iwasawa constraint, one has
\be
 \Bigl|\hache|\vK'|_g-\Big(\sum_i(\vb'^i)^2+\frac12\sum_{i<j}e^{2(\va^i-\va^j)}(\vS'_i{}^j)^2\Big)^{1/2}\Bigr|
 \leq C_n\hache|\vK|_g|g'|_g.
\ee
Under the hypotheses of~\autoref{prop:basic-bounds-timelike}, the right-hand side is bounded by $C_n\vbtot|g'|_g$.
\end{lemma}

\begin{proof}
\bse
The formula for the variation of the metric gives $e^{\va^i}|\ve'_i|_g\leq |g'|_g/\sqrt{2}$ and $2|\va'^i|\leq |g'|_g$. Hence, after multiplication by $e^{\va^i+\va^j}$, each component of $\hache\vK'$ differs from $\vb'^i$ on the diagonal or $\tfrac12 e^{\va^i-\va^j}\vS'_i{}^j$ for $i<j$ by at most $C_n\hache|\vK|_g|g'|_g$. The reverse triangle inequality for the tensor norm gives the first estimate. On the other hand, to prove the second estimate, we deduce from~\eqref{gK-expr} that
\be
 \hache^2|\vK|_g^2=\sum_i(\vb^i)^2+\frac12\sum_{i<j}e^{2(\va^i-\va^j)}(\vS_i{}^j)^2.
\ee
The first sum is bounded by $\vbtot^2$ by timelikeness, and the adjacent pairs in the second sum contribute at most $2\Ucal_{\dom}$ including the prefactor. For $j\geq i+2$, the subdominant bracket estimate used to prove the relative error estimate~\eqref{eq:relative-wall-remainders} in~\autoref{lem:squeezing-acceptable}, together with the persistent wall bound~\eqref{eq:rolling-wall-bound}, gives
\be
 e^{2(\va^i-\va^j)}(\vS_i{}^j)^2
 \lesssim_n\Xi_{\vS}^2 e^{6\hstop-2\hsub}\Ucal_{\dom}
 \lesssim_n\Phi_{2,\mathrm{rel}}\Ucal_{\dom}.
\ee
Since $\Phi_{2,\mathrm{rel}}<1$ and $\Ucal_{\dom}<-G(\vb,\vb)\leq\vbtot^2$, we obtain $\hache|\vK|_g\lesssim_n\vbtot$.
\ese
\end{proof}

\paragraph{Linearized torsion identities.}

We keep the defect in the commutator constraint when expressing $\vT'$ in terms of the frame variation.

\begin{lemma}[Linearized torsion in terms of the variation of the frame]\label{lem:some-Tp-lot}
Suppose that the Iwasawa constraint and its linearization hold. Then one has
\bel{lin-constr}
 \vT'^i{}_{jk}+\ve^{*i}(\dCscr_{jk}[U'])=\ve_j(\xi'^i_k)-\ve_k(\xi'^i_j) +\sum_m\Big(\xi'^m_k\ve^{*i}([\ve_j,\ve_m])-\xi'^m_j\ve^{*i}([\ve_k,\ve_m])-\vT^m{}_{jk}\xi'^i_m\Big).
\ee
In particular, when both the torsion identities and their linearization are satisfied, one has
\bel{Tpigeqmaxjk}
 \vT'^i{}_{jk}=\sum_m\big(\xi'^m_k\vT^i{}_{jm}-\xi'^m_j\vT^i{}_{km}-\vT^m{}_{jk}\xi'^i_m\big),\qquad i\geq\max(j,k),
\ee
and all other torsion variations are controlled by first spatial derivatives of $\xi'$ and terms of order zero in $\xi'$.
\end{lemma}

\begin{proof}
We linearize the identity $[\ve_j,\ve_k]= \sum_m\vT^m{}_{jk} \ve_m+ \Cscr_{jk}$ and use the decomposition $\ve'_k= \sum_m\xi'^m_k\ve_m$. Expanding the Lie brackets and taking the components in the frame $(\ve_i)$ yields~\eqref{lin-constr}. For $i\geq\max(j,k)$, the two derivative terms vanish by triangularity, and the remaining terms are of order zero in $\xi'$. When the torsion identities and their linearization are satisfied, we have $\Cscr_{jk}=0$ and $\dCscr_{jk}[U']=0$, which gives~\eqref{Tpigeqmaxjk}.
\end{proof}

\paragraph{Linearized Einstein constraints.}
We denote by $H$ and $J$ the Hamiltonian and momentum residuals in~\eqref{Einstein-constr-ADM}. In this subsection $H$ is a scalar. We write
\be
 S_H=(R_g+(\Tr_g\vK)^2-|\vK|_g^2)',\qquad S_J=(\dive_g\vK-d\Tr_g\vK)'.
\ee
We use the momentum identity to eliminate derivatives of $\vK'$ from the evolution of $Z$ and the Hamiltonian identity to compute the spatial divergence of $Z$.

\Needspace{8\baselineskip}
\begin{lemma}[Linearized Hamiltonian and momentum constraints]\label{lem:linear-energy-constraints}
For a variation $(g',\vK')$ at a vacuum reference, with constraint defects $S_H,S_J$ as above, one has the following identities.
\bei

\item \emph{Momentum constraint.}
\bel{linear-energy-momentum}
\aligned
 \hache\dive_g(\hache\vK')&= \hache\,d\big(\hache(\Tr_g\vK)'\big)+\hache^2 S_J+\mathcal R_J,\\
 |\mathcal R_J|_g& \lesssim_n \hache|\vK|_g|\hache\nabla g'|_g
 + \hache^2 \big(|\nabla\vK|_g+|d\log\hache|_g|\vK|_g\big)|g'|_g
 + \hache|d\hache|_g|\vK'|_g.
\endaligned
\ee
In particular, by the formula for $(\Tr_g\vK)'$ above, one obtains the \niceword{momentum identity}
\bel{linear-energy-momentum-trace}
 \hache\big(\dive_g(\hache\vK')-d\Tr_g(\hache\vK')\big)
 =\hache^2 S_J+\mathcal R_J-\hache\,d\big(\hache\langle\vK,g'\rangle_g\big).
\ee

\item \emph{Hamiltonian constraint.}
\bel{linear-energy-hamiltonian}
 \hache^2 (R_g'-S_H)= 2 \hache^2 \big(\langle\vK,\vK'\rangle_g-\langle\vK\circ\vK,g'\rangle_g-(\Tr_g\vK)(\Tr_g\vK)'\big),
\ee
where $R_g'$ denotes the variation of the scalar curvature.
\eei
\end{lemma}

\begin{proof}
\bse
Concerning the momentum constraint, varying the inverse metric and the Christoffel symbols gives
\be
 (g^{ij})'=-g^{ia}g^{jb}g'_{ab},\qquad (\Gamma^k_{ij})'=\frac12g^{km}(\nabla_i g'_{jm}+\nabla_j g'_{im}-\nabla_m g'_{ij}).
\ee
Consequently, by the definition of $S_J$, we obtain
\be
 \nabla^j\vK'_{ij}-\nabla_i(\Tr_g\vK)'-(S_J)_i=
 g^{ja}g^{kb}g'_{ab} \nabla_k\vK_{ij}
 +g^{jk} \big((\Gamma^a_{ki})'\vK_{aj}+(\Gamma^a_{kj})'\vK_{ia} \big).
\ee
Multiplying by $\hache^2$ and applying the product rule to $\hache\vK'$ and $\hache(\Tr_g\vK)'$, we obtain~\eqref{linear-energy-momentum} with
\be
 (\mathcal R_J)_i = \hache^2 \Big(g^{ja}g^{kb}g'_{ab} \nabla_k\vK_{ij} +g^{jk} \big((\Gamma^a_{ki})'\vK_{aj}+(\Gamma^a_{kj})'\vK_{ia} \big)\Big) + \hache\nabla^j\hache\,\vK'_{ij}-\hache\nabla_i\hache\,(\Tr_g\vK)'.
\ee
The desired bound follows from the formula for $(\Gamma^k_{ij})'$ and the trace identity $| (\Tr_g\vK)'|\lesssim_n |\vK'|_g+|\vK|_g|g'|_g$.
\ese
On the other hand, concerning the Hamiltonian constraint, the definition of $S_H$ gives the stated identity, since
\be
 (|\vK|_g^2)'= 2 \langle\vK,\vK'\rangle_g-2 \langle\vK\circ\vK,g'\rangle_g. \qedhere
\ee
\end{proof}

\paragraph{Propagation of the constraint defects.}
For this propagation argument we allow an arbitrary lapse $\vL>0$ and keep the shift zero, as in~\autoref{thm:stable-equations}. For the ADM evolution without sources, with $k=\Tr_g\vK$, the Hamiltonian and momentum residuals satisfy
\be
 \del_t H=-2\vL\dive_g J-4\langle d\vL,J\rangle_g+2\vL kH,\qquad \del_t J=-\frac12\vL\,dH-H\,d\vL+\vL kJ.
\ee
Indeed, the spatial components of the spacetime Ricci tensor vanish by~\eqref{Einstein-evol-ADM}. In zero-shift coordinates, the Gauss and Codazzi identities therefore give the Einstein tensor components $E_{00}=\vL^2H/2$, $E_{0i}=-\vL J_i$ and $E_{ij}=Hg_{ij}/2$. Writing the contracted Bianchi identities in coordinates, we obtain
\be
 \del_\mu(\vL\sqrt{\det g}\,E^\mu{}_{\nu})
 =\frac12\vL\sqrt{\det g}\,E^{\alpha\gamma}\del_\nu {\bf g}_{\alpha\gamma},
 \qquad {\bf g}=-\vL^2dt^2+g.
\ee
Substituting these components of $E$ and using $\del_t\sqrt{\det g}=-\vL k\sqrt{\det g}$, we recover the two evolution equations. We now specialize to the billiard-time gauge. At the vacuum reference, variations of the coefficients multiply vanishing residuals or their derivatives. Thus the same differential operator acts on $(S_H,S_J)$. When $S_g,S_{\vK}$ are added to the linearized evolution equations, the chain rule adds $D(H,J)_{(g,\vK)}[S_g,S_{\vK}]$ to the right-hand side. Here $D$ denotes the differential of the spatial constraint map.

In the absence of this forcing, the density $S_H^2+4|S_J|_g^2$ has flux $4\vL S_H S_J^\sharp$ of norm at most $\vL(S_H^2+4|S_J|_g^2)$. The lateral flux has favorable sign and the remaining terms are bounded by a constant times the density on each compact regular interval. Gronwall's inequality then propagates zero initial defects. For general sources we include the actual momentum defect in the energy estimate.

\subsection{The linearized Ricci tensor and the Hessian of the lapse}

\paragraph{Divergence form of the second derivatives.}
We use the correction $g_{k(i}Z_{j)}$ in~\eqref{eq:modified-spatial-gradient} to write the second derivatives of $g'$ as a divergence. Varying the lapse at fixed reference volume, we obtain
\bel{linear-energy-lapse-eq}
 \vL'= \frac12 \hache\Tr_g g'=-\hache\vaptot,
 \qquad \hache\,d(\vL'/\vL)= \frac12 \hache\,d\Tr_g g'.
\ee
Varying both the lapse and the connection gives
\be
\aligned
 \hache(\nabla_i\nabla_j\vL)'&= \hache\nabla_i\nabla_j\vL'-\hache(\Gamma^k_{ij})'\nabla_k\hache\\
 &= \frac12 \hache^2 \nabla_i\nabla_j\Tr_g g'
 + \frac12 \hache(\Tr_g g')\nabla_i\nabla_j\hache
  + \hache\nabla_{(i} \hache\,\nabla_{j)} \Tr_g g'
 -\hache(\Gamma^k_{ij})'\nabla_k\hache.
\endaligned
\ee
Commuting the covariant derivatives in the variation of the Ricci tensor gives
\be
 (\Ric_g)'_{ij}=-\frac12 \nabla^k\nabla_k g'_{ij}
 + \nabla_{(i} \big(\nabla^k g'_{j)k}-\frac12 \nabla_{j)} \Tr_g g'\big)+ \Riem_g*g',
\ee
where the parentheses denote symmetrization and $*$ denotes a linear combination of tensor contractions with numerical coefficients. Combining these two equations, we find that the second-order terms in $\del_t(\hache\vK')$ are
\bel{linear-billiard-ricci-lapse}
 -\frac12 \hache^2 \nabla^k\nabla_k g'_{ij}+ \hache^2 \nabla_{(i} \big(\nabla^k g'_{j)k}-\nabla_{j)} \Tr_g g'\big).
\ee

The expression inside the symmetrized derivative is the divergence-trace correction $Z$ divided by $\hache$\footnote{Among the terms with two derivatives of $g^\prime$, the Ricci term $\hache^2(\Ric_g)'$ and the lapse term $-\hache(\nabla^2\vL)'$ each contribute $-\tfrac12\hache^2\nabla^2\Tr_g g'$, the latter by~\eqref{linear-energy-lapse-eq}. Their sum gives the coefficient $-1$ of the Hessian of the trace in~\eqref{linear-billiard-ricci-lapse}.}. In terms of $F$ we obtain
\be
 \hache^2(\Ric_g)'_{ij}-\hache(\nabla_i\nabla_j\vL)'
 =-\hache\nabla^k F_{kij}+\mathcal H_{ij},
\ee
where
\be
 |\mathcal H|_g\lesssim_n
 (\hache^2|\Riem_g|_g+\hache|\nabla d\hache|_g)|g'|_g
 +|d\hache|_g|\hache\nabla g'|_g.
\ee
Indeed, differentiating the factor $\hache$ in $F$ adds the correction $\nabla^k\hache\,F_{kij}$ to $-\hache\nabla^k F_{kij}$ in~\eqref{linear-billiard-ricci-lapse}. The other terms follow from the preceding Hessian formula and the variation of the connection in~\autoref{lem:linear-energy-constraints}.

\paragraph{Coercivity of the spatial term.}
The two traces of the modified spatial gradient~\eqref{eq:modified-spatial-gradient} are

\be
 g^{ab}F_{jab}= \frac12 \hache\nabla_j\Tr_g g'-Z_j,
 \qquad g^{ab}F_{abj}= \frac12 \hache\nabla^a g'_{aj}-\frac{n+1}{2}Z_j.
\ee
Subtracting and using~\eqref{eq:modified-spatial-gradient}, we obtain
\be
 (n-2)Z_j= 2g^{ab}(F_{jab}-F_{abj}),
 \qquad \hache\nabla_k g'_{ij}= 2F_{kij}+2g_{k(i}Z_{j)}.
\ee
Hence $|F|_g\simeq_n|\hache\nabla g'|_g$ for $n\geq3$.

\paragraph{The divergence-trace correction and the Hamiltonian constraint.}
The variation of the scalar curvature is
\be
 R_g'= \nabla^i\nabla^j g'_{ij}-\Delta_g\Tr_g g'-\langle\Ric_g,g'\rangle_g .
\ee
By the definition of $Z$ and the linearized Hamiltonian constraint~\eqref{linear-energy-hamiltonian}, we obtain
\bel{linear-energy-divZ}
 \hache\dive_g Z = \hache^2 \big(S_H+2 \langle\vK,\vK'\rangle_g-2 \langle\vK\circ\vK,g'\rangle_g-2(\Tr_g\vK)(\Tr_g\vK)'\big) + \hache^2 \langle\Ric_g,g'\rangle_g+ \langle d\hache,Z\rangle_g.
\ee
Thus the energy variables and $\hache^2 S_H$ control $\hache\dive_g Z$ without further differentiation. The evolution of $Z$ uses only the momentum identity~\eqref{linear-energy-momentum-trace}.

\subsection{Symmetric evolution equations with prescribed sources}
\label{sec:linear-Sobolev-Gevrey-stability}

\paragraph{Geometric bounds at the volume scale.}
With the second spatial derivatives in divergence form, we now estimate the reference coefficients in units of $\vbtot$ and derive the symmetric system~\eqref{eq:energy-array}.

\begin{lemma}[Pointwise bounds on the reference coefficients in the energy identity]\label{lem:energy-scale}
Under the reference hypotheses of~\autoref{prop:linear-energy-pointed}, one has the following pointwise bound with constants depending only on $n,C_0$
\be
 \hache|\vK|_g+|d\hache|_g\lesssim\vbtot,\qquad |\hache\nabla(\hache\vK)|_g+\hache|\nabla d\hache|_g +\hache^2|\Riem_g|_g+|\del_t\vbtot|\lesssim\vbtot^2.
\ee
\end{lemma}

\begin{proof}
\bse
{\bf 1.} \emph{Connection coefficients.} By~\autoref{lem:subdom-brack}, each $p_i^2$ and each subdominant bracket contains at least two distinct dominant brackets. At most one exceeds $e^{-2\hsub}$. The factorization there has at most $3n$ factors counted with multiplicity. Thus every subdominant square root is at most $(1+M)^{3n/2}e^{-\hsub}$. The normalized structure coefficients, obtained by expanding $[X_j,X_k]=\sum_i c^i{}_{jk}X_i$, are
\be
 c^i{}_{jk}=e^{\va^j+\va^k-\va^i-\vatot}\vT^i{}_{jk}
 +\delta^i_k X_j(\va^k-\vatot)-\delta^i_j X_k(\va^j-\vatot).
\ee
Here $j\ne k$ in the torsion term. Its dominant contribution has absolute value at most $2\sqrt{\Ucal_{\dom}}\leq2\vbtot$. All other terms, as well as $X_i\log\hache$, are bounded by $C_n\Phi_{1,0}(1+M)^{3n/2}e^{-\hsub}\lesssim\vbtot$ by the relative error bound at order two~\eqref{eq:energy-scale-small}. Since $g(X_i,X_j)=\hache^2\delta_{ij}$, writing $\nabla_{X_j}X_k=\sum_i D^i{}_{jk}X_i$ in Koszul's formula gives
\be
 2D^i{}_{jk}=c^i{}_{jk}-c^j{}_{ki}+c^k{}_{ij}
 +2\big(\delta^i_k X_j\log\hache+\delta^i_j X_k\log\hache-\delta_{jk}X_i\log\hache\big).
\ee
Differentiating a normalized covariant component subtracts $X_j\log\hache$ from the diagonal connection for each index. This proves the connection bound. The estimate for $\hache|\vK|_g$ was proved in~\autoref{lem:linear-kinetic-comparison}.
\ese
\vskip.2cm
\noindent{\bf 2.} \emph{One further derivative.} Apply $X_\ell$ to the displayed structure coefficients, to $X_i\log\hache$ and to the orthonormal components $\vb^i,\tfrac12 e^{\va^i-\va^j}\vS_i{}^j$ of the volume-rescaled second fundamental form $\hache\vK$. Every term has the subdominant factor $p_\ell$ and at most one other square root of a bracket. The remaining factors are bounded by $C_n\Phi_{2,0}$ by the rolling bounds at order two~\eqref{equa-allbounds} and the change of frame in~\autoref{subsec:truncated-pointwise-gevrey}, including the products formed when a derivative hits an exponential. Indeed $\Xi_{\ve}^2\Xi_{\va}/R_\infty^2$, $\Xi_{\ve}\Xi_{\vS}/R_\infty$ and $(\Xi_{\ve}\Xi_{\va}/R_\infty)^2$ are all bounded by $\Phi_{2,0}$, so no additional frame factor occurs. Consequently these derivatives are bounded by $C_n\Phi_{2,0}(1+M)^{3n}e^{-\hsub}\lesssim\vbtot^2$. The covariant corrections are products of two first-order coefficients. For curvature the coefficients of $R(X_j,X_k)X_m$ are differences of $X_j D^i{}_{km}$, products of two $D$'s and contractions of $c$ with $D$. Their Euclidean norm equals $\hache^2|\Riem_g|_g$. Finally, tracing~\eqref{Einstein-evol-ADM} and using~\eqref{Einstein-constr-ADM} gives
\be
 \del_t\vbtot=-\vbtot^2+\hache^2|\vK|_g^2-\hache\Delta_g\hache,
\ee
which proves the last bound.
\end{proof}

\paragraph{Symmetric evolution equations.}

To differentiate the energy, we must account for the time dependence of the metric in each contraction. We use the \niceword{covariant time derivative} $\mathcal D_t$ along $\del_t$\footnote{We extend a spatial tensor to spacetime by spatial projection, take its spacetime covariant derivative along $\del_t$, and project each index back onto the slice. In our gauge the shift vanishes, so the spatial connection coefficients in the time direction are $\frac12 g^{k\ell}\del_t g_{\ell i}=-\vL\vK_i{}^k$ in time-independent spatial coordinates.}. It agrees with $\del_t$ on scalars and acts on a covariant two-tensor $A$ by
\be
 (\mathcal D_t A)_{ij}=\del_t A_{ij}+\vL\vK_i{}^k A_{kj}+\vL\vK_j{}^k A_{ik}.
\ee
The same correction applies to each covariant index. Since $\del_t g=-2\vL\vK$, we have $\mathcal D_tg=0$. Thus $\mathcal D_t$ commutes with the contractions defining the divergence-trace correction $Z$, and for each tensor in the energy we have
\be
 \del_t |A|_g^2=2\langle\mathcal D_t A,A\rangle_g .
\ee

\paragraph{The three source terms.}
We take $S_g$ and $S_{\vK}$ on the right-hand sides of the linearizations of~\eqref{Einstein-evol-ADM}. For the modified spatial gradient we set
\be
 (S_F)_{kij}=\frac12\hache\nabla_k(S_g)_{ij}
 -g_{k(i}\big(\hache(\dive_g S_g-d\Tr_g S_g)-2\hache^2 S_J\big)_{j)} .
\ee

\enlargethispage{3pt}
\begin{lemma}[Symmetric evolution of the linearized variables with prescribed sources]\label{lem:linear-energy-symmetric}
Under the reference hypotheses of~\autoref{prop:linear-energy-pointed}, let $(g',\vK')$ solve the linearized ADM evolution equations with sources $S_g,S_{\vK}$ and let $S_J$ be the momentum defect. In the billiard-time gauge one has
\bel{equa-dEABST}
\aligned
 \mathcal D_t g'&=-2 \hache\vK'+ \mathcal R_g+S_g,\\
 \big(\mathcal D_t(\hache\vK')\big)_{ij} &=-\vL\nabla^kF_{kij}+(\mathcal R_{\vK})_{ij}+\hache(S_{\vK})_{ij},\\
 (\mathcal D_t F)_{kij} &=-\vL\nabla_k(\hache\vK')_{ij}+(\mathcal R_F)_{kij}+(S_F)_{kij},
\endaligned
\ee
with the pointwise estimate
\be
 \vbtot|\mathcal R_g|_g+|\mathcal R_{\vK}|_g+|\mathcal R_F|_g
 \leq C\vbtot|Y|.
\ee
\end{lemma}
\begin{proof}
\bse
\noindent{\bf 1.} \emph{Evolution of the metric and the second fundamental form.}
Using the lapse variation~\eqref{linear-energy-lapse-eq} in the first linearized evolution equation, we obtain
\be
 (\mathcal D_t g')_{ij}-(S_g)_{ij}=-2 \hache\vK'_{ij}
 -\hache(\Tr_g g')\vK_{ij}+ \hache(\vK_i{}^k g'_{kj}+ \vK_j{}^k g'_{ik}).
\ee
For the second ADM equation, the variation of the quadratic term is
\be
 (\vK\circ\vK)'_{ij}=(\vK')_i{}^a\vK_{aj}+ \vK_i{}^a\vK'_{aj}-\vK_i{}^a\vK_j{}^b g'_{ab}.
\ee
Multiplying the variation of the second ADM equation by $\hache$, and using $\del_t\hache=-\hache^2 \Tr_g\vK$, we therefore find
\be
\aligned
 (\mathcal D_t(\hache\vK'))_{ij}-\hache(S_{\vK})_{ij}
 &= \hache^2(\Ric_g)'_{ij}-\hache(\nabla_i\nabla_j\vL)'
  + \hache\vL'\big((\Tr_g\vK)\vK-2 \vK\circ\vK+ \Ric_g\big)_{ij} \\
 & \quad+ \hache^2 \Big((\Tr_g\vK)'\vK_{ij}-(\vK')_i{}^a\vK_{aj}-\vK_i{}^a\vK'_{aj}
 +2 \vK_i{}^a\vK_j{}^b g'_{ab} \Big).
\endaligned
\ee
In particular, the derivative of the factor $\hache$ cancels the term $\hache^2(\Tr_g\vK)\vK'$. The Ricci and lapse calculation above gives the divergence term in the second equation and the bound
\be
 |\mathcal R_{\vK}|_g\lesssim \vbtot^2|g'|_g+\vbtot\big(\hache|\vK'|_g+|F|_g\big)
\ee
by~\autoref{lem:energy-scale}. The metric equation also gives $|\mathcal R_g|_g\lesssim \vbtot|g'|_g$.
\ese

\vskip.2cm
\noindent{\bf 2.} \emph{Evolution of spatial derivatives.} Since $\del_tg=-2 \hache\vK$, we have
\bse
\be
 \del_t\Gamma^a_{ki}=-\nabla_k(\hache\vK_i{}^a)-\nabla_i(\hache\vK_k{}^a)+ \nabla^a(\hache\vK_{ki}).
\ee
Applying $\hache\nabla$ to the first equation of~\eqref{equa-dEABST}, we obtain
\be
 \mathcal D_t(\hache\nabla_k g'_{ij})=-2 \vL\nabla_k(\hache\vK')_{ij}+\mathcal R_{kij}+\hache\nabla_k(S_g)_{ij},
\ee
where the commutator with $\mathcal D_t$ and the term $\hache\nabla\mathcal R_g$ together satisfy
\be
 |\mathcal R|_g\lesssim_n \hache|\vK|_g|\hache\nabla g'|_g+|\hache\nabla(\hache\vK)|_g|g'|_g.
\ee
\ese
Since $\mathcal D_tg=0$, contraction and substitution of the momentum identity~\eqref{linear-energy-momentum-trace} give
\bse
\be
\aligned
 \mathcal D_t Z
 &=-2 \hache\big(\dive_g(\hache\vK')-d\Tr_g(\hache\vK')\big)+\mathcal R_Z
 +\hache(\dive_g S_g-d\Tr_g S_g)\\
 &=-2\mathcal R_J+2\hache\,d\big(\hache\langle\vK,g'\rangle_g\big)+\mathcal R_Z
 +\hache(\dive_g S_g-d\Tr_g S_g)-2\hache^2 S_J,
\endaligned
\ee
where $\mathcal R_Z$ consists of contractions of $\mathcal R$. By~\eqref{eq:modified-spatial-gradient} we have
\be
 (\mathcal D_t F)_{kij}=-\vL\nabla_k(\hache\vK')_{ij}+ \frac12\big(\mathcal R_{kij}+\hache\nabla_k(S_g)_{ij}\big)-g_{k(i}(\mathcal D_t Z)_{j)}.
\ee
\ese
This gives precisely the displayed expression for $S_F$. Expanding $\nabla(\hache\vK)$ in~\autoref{lem:energy-scale} gives $\hache^2|\nabla\vK|_g\lesssim\vbtot^2$. The momentum bound~\eqref{linear-energy-momentum} and the equivalence $|\hache\nabla g'|_g\simeq_n|F|_g$ then yield $|\mathcal R_J|_g+|\mathcal R|_g+\hache|d(\hache\langle\vK,g'\rangle_g)|_g\lesssim\vbtot|Y|$, as required.
\end{proof}

\paragraph{Sources in normalized components.}
Passing to the three blocks of~\eqref{eq:energy-array}, we obtain
\bel{eq:energy-source-array}
 S=\big(\vbtot[S_g],\ [\hache S_{\vK}],\ [S_F]\big).
\ee
The Hamiltonian defect occurs only in the spatial identity~\eqref{linear-energy-divZ}. In the commuted system we add the commutators directly to the right-hand side of~\eqref{eq:energy-array}.

\subsection{Energy identity, lateral flux and proof of the estimate}
\label{subsec:energy-flux-proof}

\paragraph{Proof of Theorem~\ref{prop:linear-energy-pointed}.}
We derive the energy identity for~\eqref{eq:energy-array} on the decreasing domains $\Mcal_t$ with the fixed volume form $d\vol_{\ehat}$.
To bound $B$, we express~\eqref{equa-dEABST} in normalized components. The spatial connection terms are controlled by~\autoref{lem:energy-scale}. Time differentiation contributes $\vb^i$ on each normalized index and, for $i<j$, the frame coefficients $e^{\va^j-\va^i}\ve^{*i}(\del_t\ve_j)=e^{\va^i-\va^j}\vS_i{}^j$ by~\eqref{STab-expr}. These coefficients, $\del_t\vbtot/\vbtot$ and the corrections from $\mathcal D_t$ are bounded by $C\vbtot$. After the momentum substitution the remainders are algebraic in $Y$, so $\|B\|_{\rm op}\leq C\vbtot$ on the full component space. This allows us to use the same matrix for the commuted equations without imposing differentiated constraints.
Since $d_k=\operatorname{div}_g X_k-X_k\log\hache$ and $X_k/\hache$ is orthonormal, the derivatives of the lapse cancel and~\autoref{lem:energy-scale} gives $|d|\leq C(n,C_0)\vbtot$. For the bound by sums of absolute values at fixed first index in~\eqref{eq:linear-growth-bounds}, we take a component of largest absolute value in an eigenvector of $H$ for $\lambda_{\max}(H)$. For the operator norm bound we use $\|\sum_k d_k A^k\|_{\rm op}=|d|$ by~\eqref{eq:energy-array}. The latter bound gives $C_{\rm lin}\leq C(n,C_0)$. By symmetry we obtain
\bse
\be
 \frac12\del_t|Y|^2+\frac12\sum_k\operatorname{div}_{d\vol_{\ehat}}\big(X_k\langle A^kY,Y\rangle\big)
 =\langle HY,Y\rangle+\langle S,Y\rangle .
\ee
We integrate on the moving domain, with outward $g$-unit conormal $\nu$ and normal velocity $v_\nu$, and obtain
\be
 \frac12\dot{\mathcal E}_{\rm lin}
 \leq C_{\rm lin}\beta\mathcal E_{\rm lin}+\|S\|_{L^2}\mathcal E_{\rm lin}^{1/2}
 +\frac12\int_{\del\Mcal_t}\!\hache^{-1}
 \Big(v_\nu|Y|^2-\sum_k\nu(X_k)\langle A^kY,Y\rangle\Big)\,d\sigma_g.
\ee
\ese
The two off-diagonal blocks of $\sum_k\nu(X_k)A^k$ are adjoints with operator norm $(\sum_k\nu(X_k)^2)^{1/2}=\hache$. Thus $v_\nu<-\hache$ gives the favorable sign. We divide by $(\mathcal E_{\rm lin}+\epsilon^2)^{1/2}$ and multiply by $e^{-C_{\rm lin}\int_{\underline t}^t\beta(u)\,du}$. Integrating from $\underline t$ to $\overline t$ and letting $\epsilon$ decrease to zero, we obtain~\eqref{linear-energy-boundary-estimate}.\qed

\paragraph{Growth on the initial interval.}
To separate the initial cost from the large-time growth, we use the frame factors already included in~\eqref{equa-Phione}--\eqref{equa-Phitwo} and set
\bel{eq:cost-initial-interval}
 D(t)\coloneqq (\inf_{\Mcal_t}\vbtot)^{-2}\Phi_{2,0}(1+M)^{4n}e^{-\hsub}.
\ee
Then $C_{\rm lin}\leq C_n(1+\sup_t D(t))\leq C_n(1+C_0)$. Indeed, in the proof of~\autoref{lem:energy-scale}, $\Phi_{1,0}^2\leq\Phi_{2,0}$ bounds the first-order coefficients by $C_n(1+\sqrt D)\vbtot$. Their normalized spatial derivatives cost at most $C_n D\vbtot^2$ before the connection corrections. Products of two first-order coefficients cost at most $2C_n^2(1+D)\vbtot^2$. The second-order coefficients multiply $[g']=Y_1/\vbtot$, where $Y_1$ is the first block of $Y$. Thus $\|B\|_{\rm op}+|d|/2\leq C_n(1+D)\vbtot$, after increasing $C_n$. More precisely, in~\eqref{linear-energy-boundary-estimate} we may replace each propagator starting at $v$ by
\be
 \exp\Big(C_n\int_v^{\overline t}\beta(u)\,du\Big)
 \exp\Big(C_n\int_v^{\overline t}D(u)\beta(u)\,du\Big).
\ee
This follows by integrating the same differential inequality before taking the time supremum. Under the polynomial bounds on $M,\Phi_{2,0}$ and the power lower bound on $\hsub$, the second factor is bounded uniformly in both times, since $\beta$ is bounded and $\sup_{\Mcal_t}\vbtot^{-1}=\Obig(2+t)$ by the estimate following~\eqref{eq:rates-ridge} for a positive initial lower bound. On $[t_0,t_{\rm f}]$ it costs at most $\exp(C_n C_0\int_{t_0}^{t_{\rm f}}\beta)$. The coefficient of $\int_v^{\overline t}\beta(u)\,du$ in the first factor thus depends only on the dimension.
\par

\paragraph{Comparison with the weighted \STabLe{} variables.}
To relate $|Y|^2$ in~\eqref{eq:linear-density} to the weighted variations in~\eqref{eq:rolling-Gevrey-energy-correct}, we first define a density in the moving frame by
\be
 \Pcallin^0 = \sum_i(\vb'^i)^2 + \frac12 \sum_{i<j} \wt{i}{j}(\vS'_i{}^j)^2 + \sum_{i,k} \wtot{k}{} \big(\ve_k(\va'^i)\big)^2 + \frac12 \sum_{i,j,k}e^{2(\va^j+ \va^k-\va^i-\vatot)} \big(\ve_j(\xi'^i_k)\big)^2.
\ee

\begin{corollary}[Comparison of the symmetric energy with the weighted \STabLe\ variations]\label{cor:linear-energy-STabLe}
Under the hypotheses of~\autoref{prop:linear-energy-pointed} and the linearized Iwasawa constraint, one has
\be
 |Y|^2\simeq_{n,C_0}\vbtot^2|g'|_g^2+\Pcallin^0 .
\ee
If the commutator constraint and its linearization hold, the same equivalence holds after adding $\sum_{i,j,k}e^{2(\va^j+\va^k-\va^i-\vatot)}|\vT'^i{}_{jk}|^2$ to the right-hand side.
\end{corollary}

Under the commutator constraint and its linearization, we use $\vbtot^{-1}\leq (\inf_{\Mcal_t}\vbtot)^{-1}$ and bound each inverse exponential in the square root of the density by $e^{(n+3)\Xi_{\va}}$. Thus the sum of the unweighted $L^2$ norms of $\va',\xi',\vb',\vS',\ve(\va'),\ve(\xi')$ and $\vT'$ is bounded by $C(1+(\inf_{\Mcal_t}\vbtot)^{-1})e^{(n+3)\Xi_{\va}}\mathcal E_{\rm lin}^{1/2}$. The variation of the lapse follows from~\eqref{linear-energy-lapse-eq}. Here $\xi'$ denotes the moving-frame components. The conversion to the fixed-frame components used in~\autoref{sec:linear-objectives} is given in~\autoref{lem:energy-stable-conversion} below, including the endpoint commutators arising upon spatial differentiation.

\begin{proof}
\bse
The kinetic comparison follows from~\autoref{lem:linear-kinetic-comparison}. For the spatial terms, differentiate the normalized components of $g'$ with $X_k$. On the diagonal this gives $-2p_k\ve_k(\va'^i)$. For $i<j$ we obtain
\be
 X_k\big(e^{\va^i+\va^j}g'(\ve_i,\ve_j)\big)
 =-p_k e^{\va^j-\va^i}\ve_k(\xi'^i_j)
 +X_k(\va^j-\va^i)e^{\va^i+\va^j}g'(\ve_i,\ve_j).
\ee
Both the last coefficient and the connection terms are bounded by $C\vbtot$ as in~\autoref{lem:energy-scale}. The triangle inequality in both directions and the coercivity of $F$ give the comparison. Finally multiply~\eqref{lin-constr} by $e^{\va^j+\va^k-\va^i-\vatot}$. The two derivative terms occur with the displayed spatial weights. Each remaining product factors in the same way as
\be
 e^{\va^j+\va^k-\va^i-\vatot}\xi'^m_k\vT^i{}_{jm}
 =\big(e^{\va^k-\va^m}\xi'^m_k\big)
 \big(e^{\va^j+\va^m-\va^i-\vatot}\vT^i{}_{jm}\big).
\ee
The same factorization with $j,k$ interchanged applies to the second product, and the last uses $e^{\va^m-\va^i}\xi'^i_m$. The torsion factors are bounded by $C\vbtot$, which proves the claim.
\ese
\end{proof}

\section{Sobolev and Gevrey estimates}
\label{sec:Sobolev}

\subsection{Reference geometry and spatial norms}

\paragraph{Reference frame and spatial balls.}
We track the spatial radius and the orders of derivatives in Sobolev embedding and interpolation on the whole ball. In the fixed frame $\ehat$ we prove product and composition estimates at the same Gevrey radius and construct the cutoffs used for continuation. On a spatial slice of the pointed rolling development of~\autoref{def:rolling-region}, we use a frame $\ehat=(\ehat_i)_{1\leq i\leq n}$ fixed on $\Mcal$ or on a common neighborhood of the closed balls under consideration. Its dual coframe determines the reference metric, orientation and volume form
\be
 g_{\ehat}\coloneqq\sum_i\ehat^{*i}\otimes\ehat^{*i}, \qquad d\vol_{\ehat}\coloneqq\ehat^{*1}\wedge\cdots\wedge\ehat^{*n}.
\ee
The frame, metric and volume form are independent of time. At each time $t$ we denote the spatial radius~\eqref{eq:prescribed-spatial-radius} by $r$ and work on the whole ball
\be
 D_r\coloneqq\Mcal_t=B_{g_{\ehat}}(\gamma(t),r).
\ee
All estimates on this slice use this domain in both their hypotheses and their conclusions, with no boundary condition on the functions. We allow the centers to vary in a fixed compact subset of the frame domain and choose $r_{\rm geom}>0$ below the injectivity radius there, so that all closed balls of radius $r\leq r_{\rm geom}$ lie in that domain and in the interior of $\Mcal$. Thus the radii have a fixed upper bound, which may be chosen at most one for the small-ball estimates. Constants denoted by $\widehat C_1,\widehat C_2,\ldots$ depend only on this fixed reference geometry and $n$, independently of $r$ and the orders of derivatives. They will be chosen sufficiently large in the estimates below. We denote the reference volume of $D_r$ by $\vol_{\ehat}(D_r)\coloneqq\int_{D_r} d\vol_{\ehat}$. In particular, we have
\be
 \widehat C_1^{-1}r^n\leq \vol_{\ehat}(D_r)\leq\widehat C_1 r^n.
\ee
On a closed manifold equipped with a global frame, we may also use the entire manifold and set $r=1$ in the scale factors.

\paragraph{Spatial derivatives in the fixed frame.}
In the estimates below we use the same frame $\ehat$ for the Sobolev norms and the pointwise and integral Gevrey norms of~\autoref{subsec:truncated-pointwise-gevrey} and~\autoref{subsec:truncated-integral-gevrey}. In particular, when we differentiate a component of the moving frame $\ve$, we apply the fixed vector fields $\ehat_i$ to its scalar coefficient in $\ehat$. We write $L^p=L^p(D_r,d\vol_{\ehat})$ for $1\leq p\leq\infty$. For an ordered list $I=(i_1,\ldots,i_j)$, we set $\ehat_I f=\ehat_{i_1}\cdots \ehat_{i_j}f$, with $\ehat_\varnothing f=f$. We take derivatives in the sense of distributions. For $p=2,\infty$ and integers $k\geq0$, we set
\be
 \|f\|_{W^{k,p}}\coloneqq\max_{|I|\leq k}\|\ehat_I f\|_{L^p},\qquad
 \|f\|_{\dot W^{k,p}}\coloneqq\max_{|I|=k}\|\ehat_I f\|_{L^p}.
\ee
We write $H^k=W^{k,2}$ and $\dot H^k=\dot W^{k,2}$. For frames and coframes we apply these definitions to their scalar components relative to $\ehat$. When we normalize the volume measure, we display the volume factor explicitly as $\vol_{\ehat}(D_r)^{-1/p}\|f\|_{L^p}$.

\subsection{Sobolev embedding and interpolation on the whole ball}

\paragraph{Scaled Sobolev embedding.}
We first pass from integral to pointwise bounds on $D_r$. Rescaling to the unit ball gives a factor $r^{-n/2}$ for the volume and a factor $r$ for each additional derivative.

\begin{lemma}[Scaled Sobolev embedding]\label{lem:Sobolev-embedding}
For every integer $k\geq0$ and $f\in H^{k+1+\lfloor n/2\rfloor}(D_r)$, one has
\be
 \|f\|_{W^{k,\infty}(D_r)}
 \leq\widehat C_3 r^{-n/2}
 \max_{\substack{|I|\leq k\\ |J|\leq 1+\lfloor n/2\rfloor}}r^{|J|}\|\ehat_J\ehat_I f\|_{L^2(D_r)} .
\ee
The constant $\widehat C_3$ is independent of $r$ and $k$.
\end{lemma}

\begin{proof}
We set $m_{\rm Sob}=1+\lfloor n/2\rfloor$. It suffices to prove the zero-order estimate and apply it to $\ehat_I f$. We take $q_i=2m_{\rm Sob}/i$ for $0\leq i\leq m_{\rm Sob}$, with $q_0=+ \infty$. Rescaling the normal coordinates of the reference ball to the unit ball gives the first-order Sobolev embeddings
\be
 \|u\|_{L^{q_i}}\leq\widehat C_3^{\,1/m_{\rm Sob}}r^{n/q_i-n/q_{i+1}} \Big(\|u\|_{L^{q_{i+1}}}+r\max_j\|\ehat_j u\|_{L^{q_{i+1}}}\Big),\qquad 0\leq i<m_{\rm Sob},
\ee
after enlarging the fixed constant if necessary. The first embedding uses $2m_{\rm Sob}>n$ and the others have $1/q_{i+1}-1/q_i=1/(2m_{\rm Sob})<1/n$. Iterating on the differentiated scalars gives the estimate, with the factors depending only on $n$ included in $\widehat C_3$. At each step the derivative identity is valid in the sense of distributions, so that the usual first-order Sobolev embeddings apply on the ball. On a closed manifold the same proof uses a fixed finite system of charts and the fixed Sobolev embeddings there.
\end{proof}

\paragraph{Interpolation without boundary conditions.}

We interpolate on the whole ball without prescribing boundary traces. For $u$ smooth up to the boundary, the divergence theorem for the fixed volume form gives
\bel{H1-trace-u}
 \int_{D_r}(\ehat_i u+u\operatorname{div}_{\ehat}\ehat_i) \,d\vol_{\ehat}=\int_{\del D_r}u\,\iota_{\ehat_i}(d\vol_{\ehat}).
\ee
The boundary term need not vanish. To avoid it, we use one-dimensional interpolation along integral curves. Near the boundary we choose a basis of inward-pointing vector fields whose forward integral curves remain in $D_r$ for a time comparable to $r$.

\begin{lemma}[Interpolation between Sobolev norms]\label{lem-Sob-Sob}
Fix an integer $N\geq2$, and write
\be
 F_{N,j}\coloneqq(\widehat C_4)^j\frac{N!}{(N-j)!},\qquad 0\leq j\leq N.
\ee
Here $\widehat C_4\geq1$ is a fixed constant of the reference geometry, independent of $r$, $N$, and $j$. For $f\in H^N(D_r)$ and $1\leq j<N$, one has
\bel{interpol-dotH}
 \|f\|_{\dot H^j}\leq F_{N,j} \Big(\|f\|_{L^2}^{1-j/N}\|f\|_{\dot H^N}^{j/N} +(N/r)^j\|f\|_{L^2}\Big),
\ee
where for $j=0,N$ the given integral norms are used.
\end{lemma}

\begin{lemma}[Interpolation between pointwise and Sobolev norms]\label{lem:bounded-sobolev-whole}
Fix integers $N\geq2$ and $1\leq j<N$. For $f\in H^N(D_r)\cap L^\infty(D_r)$, one has
\bel{interpol-Lp}
 \max_{|I|=j}\|\ehat_I f\|_{L^{2N/j}} \leq F_{N,j}\Big(\|f\|_{L^\infty}^{1-j/N}\|f\|_{\dot H^N}^{j/N} +(N/r)^j \vol_{\ehat}(D_r)^{j/(2N)}\|f\|_{L^\infty}\Big)
\ee
and the equivalent estimate in normalized norms is
\be
 \vol_{\ehat}(D_r)^{-j/(2N)}\max_{|I|=j}\|\ehat_I f\|_{L^{2N/j}} \leq F_{N,j} \Big(\|f\|_{L^\infty}^{1-j/N} (\vol_{\ehat}(D_r)^{-1/2}\|f\|_{\dot H^N})^{j/N}+(N/r)^j\|f\|_{L^\infty}\Big).
\ee
At $j=0,N$ one simply has the prescribed sup-norm and top-order integral norm, respectively.
\end{lemma}

The dependence on the orders of derivatives follows from the inequalities
\be
 F_{N,j}\leq(\widehat C_4 N)^j,\qquad N^j F_{N,j}\leq(e\widehat C_4)^j\Bigl(\frac{N!}{(N-j)!}\Bigr)^2 .
\ee
Indeed, for $1\leq j\leq N$ the geometric mean of the largest $j$ integers in $\{1,\ldots,N\}$ is at least $(N!)^{1/N}\geq N/e$.

\paragraph{Proof of the two interpolation lemmas.}
{\bf 1.} \emph{Directions entering the ball.} We pull back the frame by $y\mapsto\exp_{\gamma(t)}(ry)$ from the unit ball and multiply its vectors by $r$. Denote the resulting vector fields by $\widetilde e_i$ and their coefficient matrix by $\widetilde e$. By regularity of the reference coordinates, we obtain
\bse
\be
 \|\widetilde e\|_\infty+\|\widetilde e^{-1}\|_\infty+\|\del_y\widetilde e\|_\infty\leq\widehat C_2,
\ee
uniformly in the center and radius. We choose finitely many unit vectors $a_\ell\in\RR^n$ so that for every unit covector $\nu$, some $n$ of them form a basis with $\nu(a_\ell)\leq-c_n$ and inverse matrix norm at most $c_n^{-1}$. Such a basis exists in each open hemisphere, so compactness gives a finite collection and a uniform $c_n>0$. We include the coordinate basis and set $U_\ell=\sum_i a_\ell^i\widetilde e_i$.

For $|y|\geq1/2$ we apply this property to the covector $a\mapsto (y/|y|)\cdot\widetilde e a$ after normalizing it to unit length. Its original norm is at least $\widehat C_2^{-1}$. Thus $\del_{U_\ell}|y|\leq-c_n/\widehat C_2$ initially for each selected field. While $|y|\geq1/4$, the speed and the second derivative of $|y|$ along the flow are bounded in absolute value by constants of the reference geometry. We can therefore choose $c_*>0$ uniformly so that these curves stay in the unit ball for $0\leq s\leq c_*$. For $|y|<1/2$ the speed bound alone suffices, after decreasing $c_*$ if necessary, and we use the coordinate basis in coefficient space. Returning to $D_r$, we obtain at each point a basis of fields
\bel{equa-Dzero}
 U=\sum_i a_\ell^i\ehat_i,\qquad h_0=c_* r,
\ee
whose forward curves from that point stay in $D_r$ for $0\leq h\leq h_0$. On a closed manifold we use the fields $\ehat_i$ themselves and take $r=1$.
\ese

\vskip.2cm
\noindent {\bf 2.} \emph{A maximal estimate along the curves.} For each field $U$ we define the one-sided maximal function
\bse
\be
 \mathcal M_U H(x)\coloneqq\sup_{0<h\leq h_0}\frac1h\int_0^h |H(\phi_s^U(x))|\,ds.
\ee
Here $\phi_s^U$ denotes the flow of $U$. In rescaled coordinates the change of time $s=rv$ gives averages along $U_\ell$ over intervals of length at most $c_*$. To define them for all starting points, we extend $H$ by zero and the coefficients of $U_\ell$ by composition with the nearest-point projection onto the closed unit ball. The extended fields are uniformly Lipschitz, so Gronwall's inequality gives uniform bi-Lipschitz bounds for their flows for $|s|\leq2c_*$. Since the normalized volume density is bounded above and below by positive geometric constants, we obtain
\be
 \|\mathcal M_U H\|_{L^p}\leq\widehat C_6\|H\|_{L^p},\qquad 2 \leq p\leq+ \infty.
\ee
For $2\leq p<\infty$ we bound the rescaled integral of the $p$th power by the integral over $\RR^n$, change variables by the flow at time $s$ and average over $-c_*\leq s\leq0$. The Jacobians are uniformly bounded above and below. At $\phi_s^{U_\ell}(y)$ the rescaled maximal function is bounded by the one-dimensional Hardy--Littlewood maximal function of $v\mapsto H(\phi_v^{U_\ell}(y))\mathbf 1_{[-c_*,c_*]}(v)$ evaluated at $s$. Its $L^p$ operator norm is uniform for $2\leq p\leq\infty$ by interpolation between $L^2$ and $L^\infty$. Integrating in $y$ and reversing the change of variables gives the bound since $(2c_*/c_*)^{1/p}\leq\sqrt2$. The case $p=\infty$ follows directly. On a closed manifold the same argument applies directly since the divergences of the fixed fields are bounded. We use the extensions only for this maximal estimate.
\ese

\vskip.2cm
\noindent {\bf 3.} \emph{Polynomial interpolation along an inward curve.} We first take $g$ smooth and use only curves selected in Step 1, so that all evaluations lie in $D_r$. We fix $m\geq2$, $q=m-1$ and set $\lambda_k=(k/q)^2$ for $0\leq k\leq q$. For polynomials $P$ of degree at most $q$, Lagrange interpolation gives $P'(0)=\sum_{k=0}^q w_kP(\lambda_k)$. In fact, for $1\leq k\leq q$, we obtain
\bse
\be
 |w_k|=\lambda_k^{-1}\frac{2(q!)^2}{(q-k)!(q+k)!}\leq\frac{2q^2}{k^2},\qquad w_0=-\sum_{k=1}^q w_k .
\ee
To obtain the formula for $|w_k|$, we differentiate the $k$th Lagrange basis polynomial at zero, yielding $\lambda_k^{-1}\prod_{1\leq l\leq q,\ l\neq k}\lambda_l/|\lambda_l-\lambda_k|$. Substituting $\lambda_l=(l/q)^2$ gives the factorial ratio above. Consequently $\sum_{k=0}^q|w_k|\leq C_n m^2$. For $0<h\leq h_0$ we take $P$ to be the Taylor polynomial of degree $m-1$ at zero of $s\mapsto g(\phi_{hs}^U(x))$. Since $P^\prime(0)=hUg(x)$, we divide by $h$, estimate the integral remainder and average over $h\in[H/2,H]$ to obtain
\be
 |Ug(x)|\leq C_n m^2 \Big(H^{-1}\mathcal M_U g(x)+ \frac{H^{m-1}}{(m-1)!}\mathcal M_U(U^m g)(x)\Big), \qquad 0<H\leq h_0 .
\ee
For $k>0$ the average of $|g(\phi_{\lambda_k h}^U(x))|$ is bounded by $2\mathcal M_U g(x)$, and for $k=0$ we use continuity. Each Taylor remainder is bounded by $h^m\mathcal M_U(U^m g)(x)/(m-1)!$. When both maximal functions are positive, we take $H$ to be the smaller of $h_0$ and $((m-1)!\mathcal M_Ug/\mathcal M_U(U^m g))^{1/m}$. Using $((m-1)!)^{1/m}\geq cm$ and $h_0=c_* r$, we obtain
\be
 |Ug|\leq \widehat C_5 \Big(m(\mathcal M_U g)^{1-1/m}(\mathcal M_U(U^m g))^{1/m} + \frac{m^2}{r}\mathcal M_U g\Big).
\ee
If $\mathcal M_U g=0$, we let $H\to0$ in the preceding estimate with free $H$. If $\mathcal M_U(U^m g)=0$, we take $H=h_0$. At each point $x$, the chosen inward $U$'s form a uniformly conditioned basis of constant combinations of the $\ehat_i$. Thus the same bound holds for each $\ehat_i g$ after summing the right-hand sides over the finite collection. Since the coefficients of $U$ are constant, the sum of absolute coefficients in the expansion of $U^m g$ in ordered derivatives is $(\sum_i|a_\ell^i|)^m\leq n^{m/2}$. No commutation is needed.
\ese

\vskip.2cm
\noindent  {\bf 4.} \emph{Interpolation of all ordered derivatives.} In the Sobolev case we put $p_j=2$ for $0\leq j\leq N$. In the bounded case we put $p_j=2N/j$, with $p_0=+ \infty$. We let $X_j=\vol_{\ehat}(D_r)^{-1/p_j}\max_{|I|=j}\|\ehat_I f\|_{L^{p_j}}$. We apply the preceding pointwise estimate to $g=\ehat_J f$ for $|J|=j-1$ and $m=N-j+1$. The relation
\bse
\be
 \frac1{p_j}=\frac{1-1/m}{p_{j-1}}+ \frac{1/m}{p_N}
\ee
and $p_j\leq p_{j-1}$ allow us to use H\"older's inequality and the maximal bounds in normalized norms. The factor $n^{m/2}$ costs at most $\sqrt n$ after the $m$-th root. With $\widehat C_7\geq1$ independent of $N,j,r$, we obtain
\be
 X_j\leq\widehat C_7 m \big(X_{j-1}^{1-1/m}X_N^{1/m}+ \frac{m}{r}X_{j-1}\big),\qquad 1\leq j<N.
\ee
When $X_0>0$, we set $\lambda\coloneqq\max(r(X_N/X_0)^{1/N},N)$ and $Y_j\coloneqq r^jX_j/(X_0\lambda^j)$. The two terms in parentheses become $Y_{j-1}^{1-1/m}Y_N^{1/m}$ and $(m/\lambda)Y_{j-1}$ after rescaling. Since $m\leq N\leq\lambda$, $Y_N\leq1$ and $Y_0=1$, induction gives
\be
 Y_j\leq 2 \widehat C_7(N-j+1)\max(1,Y_{j-1}) \leq (2 \widehat C_7)^j\frac{N!}{(N-j)!} .
\ee
\ese
Therefore $X_j\leq r^{-j}F_{N,j}X_0\lambda^j$, with the single choice $\widehat C_4=\max(1,2 \widehat C_7)$, independently of $r$, $N$, and $j$. This gives both desired estimates after undoing the volume normalization. If $X_0=0$ then $f=0$.

For $f\in H^N(D_r)$ the same argument applies along almost every selected curve. Indeed, local equivalence with coordinate derivatives gives $g=\ehat_J f\in H^m_{\rm loc}(D_r)$. In a countable cover by flow charts for each of the finitely many fields, Fubini's theorem gives one-dimensional $H^m$ representatives with the prescribed weak derivatives on almost every flow line. On overlaps these representatives agree by continuity, and their derivatives at the starting point agree almost everywhere with the weak derivatives along $U$. Since the selected curve segments from interior points are compactly contained in $D_r$, the integral Taylor formula in Step 3 applies for almost every starting point. Starting from $X_0,X_N<\infty$, the maximal estimate and H\"older's inequality then give finiteness of each successive $X_j$ and the same recurrence.\qed

\subsection{Dependence on the spatial radius and the orders of derivatives}

\paragraph{Scaling of the interpolation estimates.}

For $1\leq j<N$, the mixed terms in the interpolation estimates~\eqref{interpol-dotH} and~\eqref{interpol-Lp} have coefficient $F_{N,j}\leq(\widehat C_4 N)^j$. In normalized norms the lower-order terms have coefficient $(N/r)^jF_{N,j}\leq(\widehat C_4 N^2/r)^j$. In ordinary norms their powers of $r$ are respectively $-j$ and $-j+nj/(2N)$. In particular, the normalized form of~\eqref{interpol-Lp} gives
\be
 r^j\vol_{\ehat}(D_r)^{-j/(2N)}\max_{|I|=j}\|\ehat_I f\|_{L^{2N/j}}\leq F_{N,j} \Big(\|f\|_\infty^{1-j/N}\Big(\frac{r^N\|f\|_{\dot H^N}}{\vol_{\ehat}(D_r)^{1/2}}\Big)^{j/N} +N^j\|f\|_\infty\Big).
\ee
For $N=2j$ we have $N^j F_{N,j}\geq(2\widehat C_4)^j j^{2j}$. Hence, for $1<s<2$, even division by $(j!)^s$ leaves growth faster than any fixed exponential in $j$. In the integral Gevrey product estimate~\eqref{eq:gevrey-algebra-whole} we avoid this factor by applying Sobolev embedding to the factor with fewer derivatives.

\paragraph{Volume normalization along an observer.}

When an integral energy is divided by $\vol_{\ehat}(\Mcal_t)$, its differential inequality acquires the term $-\del_t\log\vol_{\ehat}(\Mcal_t)$ times the normalized energy. For the moving ball $\Mcal_t=D_{r(t)}$ we have
\bel{eq:rolling-volume-log-derivative}
 \Bigl|\del_t\log\vol_{\ehat}(\Mcal_t)-n\frac{\dot r(t)}{r(t)}\Bigr| \leq\widehat C_{10}\big(r(t)|\dot r(t)|+r(t)^2|\dot\gamma(t)|_{g_{\ehat}}\big).
\ee
Indeed, the normal-coordinate volume density at $\gamma$ is a smooth function $J(\gamma,y)$ with $J(\gamma,0)=1$ and vanishing first $y$-derivatives at zero. Writing
\be
 \vol_{\ehat}(\Mcal_t)=r(t)^n v(\gamma(t),r(t)),\qquad v(\gamma,r)\coloneqq\int_{|y|<1}J(\gamma,ry) \,dy,
\ee
we obtain $v\geq\widehat C_1^{-1}$ and $|\del_r v|\leq C r$. Since $J(\gamma,0)=1$ and $\del_y J(\gamma,0)=0$ for every center, Taylor expansion of $d_\gamma J$ also gives $|d_\gamma v|_{g_{\ehat}}\leq C r^2$. Differentiating the volume gives~\eqref{eq:rolling-volume-log-derivative}. The error on the right is integrable for the decreasing radii and finite-length spatial observer curves of~\autoref{def:rolling-region} (cf.~\eqref{mathringR-3-value}). Integrating the full logarithmic derivative, we obtain
\be
 \int_{t_0}^t -\del_u\log\vol_{\ehat}(\Mcal_u)\,du=\log\frac{\vol_{\ehat}(\Mcal_{t_0})}{\vol_{\ehat}(\Mcal_t)} = n\log\frac{r(t_0)}{r(t)}+ \Obig(1).
\ee
Here we take $\Xi_{\ve}$ constant as in~\eqref{std-rolling-zero}. By~\eqref{mathringR-3-value} we have $r(t)=3n(1+\Xi_{\ve})\int_t^\infty e^{-(n-1)\hsub(u)}\,du$. We specialize to $\hsub(t)=c(1+t)^\eta$, with $c>0$ and $0<\eta<1/4$. By l'H\^opital's rule and the formula for $\dot r$, we obtain
\be
 r(t)\sim\frac{3n(1+\Xi_{\ve})}{(n-1)c\eta}(1+t)^{1-\eta}e^{-(n-1)\hsub(t)},\qquad -\frac{\dot r(t)}{r(t)}\sim(n-1)c\eta(1+t)^{\eta-1}.
\ee
More generally, integrating over $[t,t+1]$ gives $r(t)\geq3n(1+\Xi_{\ve}) e^{-(n-1)\hsub(t+1)}$ for nondecreasing $\hsub$. Thus the accumulated contribution is at most $C+n(n-1)\hsub(t+1)$. On an infinite rolling development, fix $x\in\Mcal_{t+1}$. By nesting, $x\in\Mcal_u$ for $t\leq u\leq t+1$. Integrating $\del_t\vatot=\sum_i\vb^i$ at $x$ and using the order-zero rolling bounds~\eqref{equa-some-bounds}, we obtain $\vatot(t+1,x)\leq a_*(t)+n\deltab$. By admissibility and compression, $\hsub(t+1)\leq\hcomp(t+1)/(4n^2)\leq(a_*(t)+n\deltab)/(4n^2)$ at late times. The energy estimate of~\autoref{sec:energy} uses the unnormalized integral and incurs no such term.

\subsection{Comparison of Gevrey norms and changes of frame}

\label{subsec:Gevrey}

\paragraph{Integral-to-pointwise estimates.}

We compare the integral norm~\eqref{eq:truncated-Gevrey-norms} and the pointwise norm of~\autoref{subsec:truncated-pointwise-gevrey} on $D_r$ at the same radius $R$, using the fixed frame $\ehat$.

\begin{lemma}[Comparison of integral and pointwise Gevrey norms]\label{lem:comparison-Gevrey-whole}
Let $m_{\rm Sob}=1+\lfloor n/2\rfloor$. For $s>1$, $R>0$ and $0\leq N<\infty$, one has
\be
 \|f\|_{G^\infty_{s,R|N}}\leq\widehat C_3 r^{-n/2} \sqrt{N+1}\sum_{k=0}^{m_{\rm Sob}}(r/R)^k\Bigl(\frac{(N+k)!}{N!}\Bigr)^s \|f\|_{G^2_{s,R|N+m_{\rm Sob}}}
\ee
and conversely one has
\be
 \|f\|_{G^2_{s,R|N}}\leq \vol_{\ehat}(D_r)^{1/2}\|f\|_{G^\infty_{s,R|N}}.
\ee
For $\sigma>1/2$, one also has the following estimate with a polynomial weight
\bel{eq:gevrey-comparison-polynomial-moment}
 \|f\|_{G^\infty_{s,R|N}}\leq \widehat C_3 r^{-n/2}\Big(1+\frac{1}{2\sigma-1}\Big)^{1/2} \sum_{k=0}^{m_{\rm Sob}}(r/R)^k \,\Big(\sum_{j=0}^{N+m_{\rm Sob}}(j+1)^{2(s m_{\rm Sob}+\sigma)}\frac{R^{2j}}{(j!)^{2s}} \sum_{|I|=j}\|\ehat_I f\|_2^2\Big)^{1/2}.
\ee
This estimate also holds for $N=+\infty$ when the moment on the right is finite.
\end{lemma}

The first bound costs at most $(m_{\rm Sob}+1)\sqrt{N+1}(N+m_{\rm Sob})^{s m_{\rm Sob}}\max(1,(r/R)^{m_{\rm Sob}})$ besides $\widehat C_3 r^{-n/2}$. The polynomial moment in~\eqref{eq:gevrey-comparison-polynomial-moment} allows us to pass to all orders at the same radius. The converse bound is uniform in $N$.

\begin{proof}
We apply~\autoref{lem:Sobolev-embedding} to each $\ehat_I f$ with $|I|=j$ and take the square sum over $I$. Each multi-index of length $j+k$ occurs once, with weight ratio $R^{-k}((j+k)!/j!)^s$. For finite $N$ we bound this ratio by its value at $j=N$ and apply Cauchy--Schwarz in $j$. Conversely, we use $\|u\|_2\leq\vol_{\ehat}(D_r)^{1/2}\|u\|_\infty$ and $\ell^1\subset\ell^2$. For the weighted estimate we first apply Cauchy--Schwarz with factors $(j+1)^{-\sigma}$ and $(j+1)^{\sigma}$. We then use $(j+1)^{\sigma}((j+k)!/j!)^s\leq(j+k+1)^{s m_{\rm Sob}+\sigma}$ for $k\leq m_{\rm Sob}$ and $\sum_{j\geq0}(j+1)^{-2\sigma}\leq1+(2\sigma-1)^{-1}$. Monotone convergence gives the full estimates.
\end{proof}

\paragraph{Gevrey norms in local coordinates.}

For the probability measures and the projection onto the constraint set in~\autoref{part:3}, we also use a finite Gevrey atlas on a compact manifold, possibly with boundary. On a domain $D$ we define the truncated \niceword{local-coordinate Gevrey norm} of $\mathcal D_{s,R}(D)$ by
\bel{eq:projection-Gnorm}
 \|f\|_{s,R|N;D}^2 \coloneqq\sum_{\rm charts}\sum_{\substack{\alpha\in\mathbb N^n\\|\alpha|\leq N}}
 \frac{R^{2|\alpha|}}{(|\alpha|!)^{2s}}\|\del^\alpha f\|_{L^2}^2,
\ee
where the component norms are taken in the prescribed compact coordinate subdomains covering $D$, including half-balls at boundary points. On pairs of tensors we use the sum of their norms (equivalent to the quadratic Hilbert norm). The unrestricted norm $\|f\|_{s,R;D}$ corresponds to $N=+\infty$, as used in \autoref{part:3}. The finite norms control Sobolev norms through order $N$ and the full norm controls every finite order. For a Cauchy sequence, the $L^2$ limits of all derivatives agree with the distributional derivatives of the limit on each chart, which proves completeness. For $s>1$, comparison with the frame Gevrey class requires the atlas and frame coefficients to be Gevrey of order $s$.

\paragraph{Dependence on the differentiation frame.}

In a chart write $\ehat_i=\sum_\alpha A_i^\alpha\del_\alpha$. Suppose that for $|J|\leq N$
\be
 |\del_J A_i^\alpha|\leq M_A R^{-|J|}(|J|!)^s,\qquad |\del_J f|\leq M_f R^{-|J|}(|J|!)^s.
\ee
With $C_s\coloneqq2/(1-2^{1-s})$, the ordered Leibniz rule gives
\be
 |\del_J \ehat_I f|\leq M_f \max(1,n C_s M_A)^{|I|}R^{-(|I|+|J|)}((|I|+|J|)!)^s,\qquad |I|+|J|\leq N.
\ee
Indeed, when we insert one frame derivative, the coefficient for $\ell$ of the $k=|J|$ coordinate derivatives falling on $A$ is bounded, after normalization, by $\binom{k}{\ell}\binom{k+|I|+1}{\ell}^{-s}\leq\binom{k}{\ell}^{1-s}$. The sum is at most $C_s$ by symmetry and $\binom{k}{\ell}\geq2^\ell$ for $2\ell\leq k$. This proves the estimate by induction on the length of the multi-index. At the same radius the cost can grow exponentially with $N$. Indeed, for $\ehat_i=L\del_i$ with $L>1$, the ratio of the truncated pointwise norms of $e^{i\lambda x^1}$ in the two frames tends to $L^N$ as $\lambda\to\infty$. We therefore fix $\ehat$ before choosing the Gevrey radius.

\subsection{Differentiation, products and composition}

\label{subsec:Gevrey-calculus}

\paragraph{Differentiation at a fixed Gevrey radius.}

We return to the fixed frame $\ehat$. Thus $[\del_t,\ehat_I]=0$ for every multi-index $I$. We identify the spatial commutators in~\autoref{subsec:energy-fixed-frame} and include them in the energy estimate.

\begin{lemma}[Cost of spatial differentiation in truncated Gevrey norms]\label{lem:diff-Gev}
For $q=2$ or $q=\infty$, $s>1$, $R>0$, and $0\leq N<\infty$, one has
\be
 \|\ehat_i f\|_{G^q_{s,R|N}}\leq \frac{(N+1)^s}{R}\|f\|_{G^q_{s,R|N+1}}.
\ee
More generally for $|I|=k$, the coefficient is $R^{-k}((N+k)!/N!)^s$ and the truncation on the right is $N+k$.
\end{lemma}

\begin{proof}
Appending $I$ restricts the square sum to multi-indices ending in $I$ and introduces the weight ratio $R^{-k}((j+k)!/j!)^s$ at order $j$. Its maximum occurs at $j=N$. For the full norms we keep this ratio inside the sum. Since $(j+k)!/j!\leq k!(j+1)^k$, a weight $(j+1)^{ks}$ on each block of order $j+k$ suffices, with coefficient $R^{-k}(k!)^s$. For $R=\kappa r$ the spatial factor is $(\kappa r)^{-k}$.
\end{proof}

\paragraph{Product estimates.}

For an ordered multi-index $I$ of length $N$, we partition its positions into $k$ labelled subsets, possibly empty, preserving the order in each subsequence of indices. Without commuting derivatives, we obtain
\be
\ehat_I(f_1\cdots f_k)= \sum_{I=I_1\sqcup\cdots\sqcup I_k} \ehat_{I_1}(f_1)\cdots\ehat_{I_k}(f_k).
\ee
For specified lengths $N_1+ \cdots+N_k=N$ there are $N!/(N_1!\cdots N_k!)$ terms, and the total number is $k^N$. For $s>1$, when multiplying by the Gevrey weight, the coefficient contributed by each choice of lengths is bounded by
\be
 \frac{N!}{N_1!\cdots N_k!} \frac{R^N/(N!)^s}{\prod_{j =1}^k R^{N_j}/(N_j!)^s} = \Big(\frac{N!}{N_1!\cdots N_k!} \Big)^{1-s} \leq1.
\ee

The following product estimates hold with constant one, independently of the truncation order, the spatial radius and the weight.

\begin{lemma}[Pointwise and mixed Gevrey product estimates]
Let $s>1$, $R>0$, and $N\geq0$. One has
\be
 \|f_1\cdots f_k\|_{G^\infty_{s,R|N}}\leq\prod_{j=1}^k\|f_j\|_{G^\infty_{s,R|N}}
\ee
and for a nonnegative measurable weight $W$ one has the \niceword{mixed product estimate}
\bel{eq:gevrey-mixed-weighted-product}
\Big(\sum_{j=0}^N\sum_{|I|=j}\frac{R^{2j}}{(j!)^{2s}}\|W\ehat_I(fg)\|_2^2\Big)^{1/2} \leq\|g\|_{G^\infty_{s,R|N}} \Big(\sum_{j=0}^N\sum_{|I|=j}\frac{R^{2j}}{(j!)^{2s}}\|W\ehat_I f\|_2^2\Big)^{1/2}.
\ee
\end{lemma}

\begin{proof}
For each partition, the square sum over multi-indices separates into square sums for the factors, with $W$ kept on the $L^2$ factor. The coefficient above is at most one. Extending the sequences of weighted norms by zero beyond $N$, we apply Young's inequality in $\ell^1$ for the pointwise product and $\ell^2*\ell^1\subset\ell^2$ for the mixed product.
\end{proof}

\begin{lemma}[Integral Gevrey product estimate at a fixed radius]\label{lem:gevrey-algebra-whole}
Fix $s>1$, $R>0$, and $m_{\rm Sob}=1+ \lfloor n/2 \rfloor$. For $N\geq2m_{\rm Sob}$ and $f,g\in G^2_{s,R|N}(D_r)$, one has the \niceword{integral Gevrey product estimate}
\bel{eq:gevrey-algebra-whole}
 \|fg\|_{G^2_{s,R|N}}\leq \widehat C_3 C_{s,n}\,r^{-n/2} \max(1,(r/R)^{m_{\rm Sob}})\|f\|_{G^2_{s,R|N}}\|g\|_{G^2_{s,R|N}},
\ee
where one may take $C_{s,n}\coloneqq 2(m_{\rm Sob}+1)\sum_{j\geq0}2^{-(s-1)j}(j+m_{\rm Sob})^{s m_{\rm Sob}}<+ \infty$, but the geometric constant can be enlarged independently of $s,R$ and the orders of derivatives.
\end{lemma}

Thus $\vol_{\ehat}(D_r)^{-1/2}\|\cdot\|_{G^2_{s,R|N}}$ has a uniform product bound as $r\to0$ if $R/r$ stays bounded below by a positive constant. Iteration preserves $R$.

\begin{proof}
For a scalar $u$ define the sequences
\bse
\be
 A_j(u)\coloneqq\frac{R^j}{(j!)^s} \Big(\sum_{|I|=j}\|\ehat_Iu\|_2^2 \Big)^{1/2},\qquad B_j(u)\coloneqq\frac{R^j}{(j!)^s} \Big(\sum_{|I|=j}\|\ehat_Iu\|_\infty^2 \Big)^{1/2}.
\ee
In particular $\|A(u)\|_{\ell^2(0,\ldots,N)}=\|u\|_{G^2_{s,R|N}}$. Applying the scaled Sobolev embedding to each composition $\ehat_Iu$ separately and then taking the square sum yields
\be
 B_j(u)\leq\widehat C_3 r^{-n/2} \sum_{k=0}^{m_{\rm Sob}} (r/R)^k\Bigl(\frac{(j+k)!}{j!}\Bigr)^s A_{j+k}(u).
\ee
Here the sum over $I,J$ at prescribed lengths $j,k$ is the sum over all compositions of length $j+k$, each counted once. We only use this estimate for $j\leq N/2$, for which $j+m_{\rm Sob}\leq N$. Consequently, with $K\coloneqq\widehat C_3 r^{-n/2}\max(1,(r/R)^{m_{\rm Sob}})$, we obtain
\be
 B_j(u)\leq (m_{\rm Sob}+1)K(j+m_{\rm Sob})^{s m_{\rm Sob}}\|u\|_{G^2_{s,R|N}}.
\ee
At order $m\leq N$ we place the factor with fewer derivatives in $L^\infty$. Summing over partitions as in the mixed estimate gives
\be
 A_m(fg)\leq\sum_{0\leq j\leq m/2}\binom mj^{1-s} \big(B_j(f)A_{m-j}(g)+B_j(g)A_{m-j}(f)\big).
\ee
\ese
Since $\binom mj\geq2^j$ for $2j\leq m$, each convolution kernel is bounded by the summable sequence $(m_{\rm Sob}+1)K\,2^{-(s-1)j}(j+m_{\rm Sob})^{s m_{\rm Sob}}$ times the corresponding Gevrey norm. Young's inequality gives~\eqref{eq:gevrey-algebra-whole}, uniformly in $N\geq2m_{\rm Sob}$. We pass to the limit by monotone convergence. For $N<2m_{\rm Sob}$ we may use the mixed estimate or allow $m_{\rm Sob}$ additional derivatives.
\end{proof}

\paragraph{Estimates for compositions.}

Let $f$ take values in a compact subset of the domain of an analytic map $F$, with $\|D^kF\|\leq ML^k k!$ on the range for $k\geq0$. For $\vbtot^{-1}$ in~\autoref{lem:energy-coefficient-structure} below the constants depend on the lower bound for $\vbtot$. If the sum of the positive-order seminorms of the components of $f$ is at most $A$, the ordered chain rule gives
\be
 \|F(f)\|_{G^\infty_{s,R|N}}\leq M\Bigl(1+\sum_{k=1}^N\frac{(LA)^k}{(k!)^{s-1}}\Bigr).
\ee
Indeed, the normalized coefficient is $(j_1!\cdots j_k!/j!)^{s-1}$ for positive block lengths $j_1+\cdots+j_k=j$. The multinomial coefficient is at least $k!$ (permutations of $k$ distinct blocks already give this many distinct arrangements). Taking the square sum over multi-indices and summing in the block lengths costs at most $A^k$ by the convolution argument. The chain-rule factor $1/k!$ cancels the factorial from the derivatives of $F$. The series is convergent for every finite $A$, and is bounded, including its constant term, by $2\exp((s-1)(2LA)^{1/(s-1)})$ uniformly in $N$. Indeed, for any $p>0$ the term $x^k/(k!)^p$ is bounded by $2^{-k}\exp(p(2x)^{1/p})$, by the exponential series. For differences we apply the same estimate to $DF$ along the segment between the inputs and use the product bound, provided the segment stays in a compact subset of the analytic domain.

\subsection{Gevrey estimates for exponential wall weights}

\paragraph{Differentiation of exponential weights.}

Let $\varphi$ be a real-valued scalar with $\|\varphi\|_{\dot{G}^\infty_{s,R|N}}\leq A$. For $1\leq j=|I|\leq N$ the chain rule gives the pointwise relative bound
\bel{eq:relative-gevrey-exponential}
 e^{-\varphi}\frac{R^j}{(j!)^s}|\ehat_I(e^{\varphi})|\leq \sum_{k=1}^j\frac{A^k}{(k!)^s}.
\ee
The exponential keeps the factor $e^{\varphi}$ and leaves $1/k!$ in the chain rule. Taking the square sum over multi-indices before summing over orders gives the \niceword{relative exponential estimate}
\bel{eq:relative-gevrey-exponential-summed}
 \sum_{j=0}^N\frac{R^j}{(j!)^s} \Big(\sum_{|I|=j}\|e^{-\varphi}\ehat_I(e^{\varphi})\|_\infty^2\Big)^{1/2}\leq\sum_{k=0}^N\frac{A^k}{(k!)^s}\leq \min(e^A,e^{sA^{1/s}}).
\ee
The last inequality follows from $(k!)^s\geq k!$ and $\sum_k x_k^s\leq(\sum_k x_k)^s$ with $x_k=A^{k/s}/k!$. For a wall product $\omega=\prod_A e^{-2k_Aw_A\cdot\va}$ with nonnegative integers $k_A$, we set $\varphi=-2\sum_A k_Aw_A\cdot\va$ and use
\be
 \|\varphi\|_{\dot{G}^\infty_{s,R|N}}\leq2\sum_A k_A\sum_i |w_{A,i}|\,\|\va^i\|_{\dot{G}^\infty_{s,R|N}} .
\ee
For $\varphi=-2z\cdot\va$, multiplication of the relative exponential estimate~\eqref{eq:relative-gevrey-exponential-summed} by $\|e^{\varphi}\|_\infty$ gives the first inequality in~\eqref{expo-Gevrey-za}. The same product and differentiation rules apply to the monomials of~\autoref{lem:zpi-bound} below.

\paragraph{Weighted Gevrey products with wall factors.}

For $\omega=e^{\varphi}>0$, the same argument as for~\eqref{eq:gevrey-mixed-weighted-product} gives
\bel{eq:weighted-wall-product-Gevrey}
\Big(\sum_{j=0}^N\sum_{|I|=j}\frac{R^{2j}}{(j!)^{2s}}\|\ehat_I(\omega f)\|_2^2\Big)^{1/2} \leq e^{\min(\|\varphi\|_{\dot{G}^\infty_{s,R|N}},s\|\varphi\|_{\dot{G}^\infty_{s,R|N}}^{1/s})} \Big(\sum_{j=0}^N\sum_{|I|=j}\frac{R^{2j}}{(j!)^{2s}}\|\omega\ehat_I f\|_2^2\Big)^{1/2}.
\ee
We factor $\omega$ out of each derivative of $\omega$ and apply~\eqref{eq:relative-gevrey-exponential-summed} to the relative derivatives. This costs no power of $r^{-1}$ and preserves $R$. Now let $\varphi$ be a fixed linear combination of the exponents. Assume the pointwise Gevrey bounds~\eqref{std-rolling-high} at a reference radius $R_{\infty,0}>0$ through order $N\leq\Kmax(t)$. Since the seminorm starts at order one, for $R_{\rm en}\leq R_{\infty,0}$ we obtain
\be
 \|\varphi\|_{\dot{G}^\infty_{s,R_{\rm en}|N}}\leq\frac{R_{\rm en}}{R_{\infty,0}}\|\varphi\|_{\dot{G}^\infty_{s,R_{\infty,0}|N}}\lesssim\frac{R_{\rm en}}{R_{\infty,0}}t.
\ee
If $R_{\infty,0}^{-1}$ grows at most polynomially, $R_{\rm en}\lesssim e^{-Ca_*(t)}$ with $C>0$ and $a_*(t)\geq\hcomp(t)\gtrsim(2+t)^\eta$ for some $\eta>0$, then the radii are eventually ordered and the last bound tends to zero. Thus the multiplier in~\eqref{eq:weighted-wall-product-Gevrey} tends to one uniformly in the allowed orders. At $R_{\infty,0}$ the bound allows growth of order $\exp(C_s t^{1/s})$.

\subsection{Construction and rescaling of a Gevrey cutoff}

\paragraph{An explicit monotone cutoff.}

We use the following cutoff to construct volume-preserving spatial variations in the proof of~\autoref{prop:two-restart} below and for the local constructions of~\autoref{app:projection-Gevrey}.

\begin{lemma}[Gevrey regularity of a monotone cutoff]\label{lem-cutoff}
Consider the cutoff function defined, for any $\sigma>0$,  by
\be
  \chi(x) \coloneqq \frac{\psi_\sigma(1+x)}{\psi_\sigma(1+x)+ \psi_\sigma(1-x)}, \qquad
  \psi_\sigma(x) \coloneqq \begin{cases}
    \exp(-x^{- \sigma}), \quad  & x > 0, \\
    0, \quad &  x \leq 0.
  \end{cases}
\ee
The function $\chi$ is Gevrey of order $1+1/\sigma$ for every $\sigma>0$. There exist constants $C_\sigma,L_\sigma>0$ with
\be
\|\chi^{(k)} \|_{L^\infty(\RR)} \leq C_\sigma L_\sigma^k(k!)^{1+1/\sigma}.
\ee
For $s=1+1/\sigma$ one has $\|\chi\|_{G^\infty_{s,R|N}}\leq C_\sigma\sum_{j=0}^N(RL_\sigma)^j$, uniformly bounded in $N$ if $RL_\sigma<1$.

The cutoff satisfies for every $\sigma>0$ the elementary properties
\bel{cutoff-chi}
 \chi(x)=0\quad(x\leq-1),\quad \chi(x)=1\quad(x\geq1),\quad \chi(0)=1/2,\quad \chi'(x)>0\quad(-1<x<1).
\ee
\end{lemma}

\begin{proof}
\bse
For $x>0$, a complex disk $|z-x|\leq c_\sigma x$ can be chosen so that $\Re(z^{- \sigma}) \geq x^{- \sigma}/2$. Cauchy's estimate gives
\be
 |\psi_\sigma^{(k)}(x)|\leq k!(c_\sigma x)^{-k}e^{-x^{- \sigma}/2} \leq C_\sigma^{k+1}(k!)^{1+1/\sigma}.
\ee
The second Cauchy bound follows by maximizing $x^{-k}e^{-x^{-\sigma}/2}$ over positive $x$ and using $k!\geq (k/e)^k$ for $k\geq1$. For every fixed $k$, the first Cauchy bound tends to zero as $x\downarrow0$, so the extension by zero is smooth and flat there. The denominator $d(x)\coloneqq\psi_\sigma(1+x)+\psi_\sigma(1-x)$ lies in $[e^{-1},2]$, since at least one of $1+x,1-x$ is at least $1$. Let $s=1+1/\sigma$. At any fixed Gevrey radius $R$ where the two translated functions have finite truncated pointwise Gevrey norms, the analytic composition estimate applied to $y\mapsto y^{-1}$ bounds its inverse by
\be
 \|d^{-1}\|_{G^\infty_{s,R|N}}\leq e\sum_{k=0}^N\frac{1}{(k!)^{s-1}}\,\bigl(e\|d\|_{\dot{G}^\infty_{s,R|N}}\bigr)^k.
\ee
Indeed, the derivatives of $y\mapsto1/y$ on $[e^{-1},2]$ are bounded by $e^{k+1}k!$. For $RC_\sigma<1$ the Cauchy bound makes the norms of both translates uniform in $N$. The product estimate gives the same conclusion for $\chi$ at this radius. Reading off each term gives the derivative bounds.
The endpoint values follow directly. On $(-1,1)$ the two summands in $d$ are positive and their derivatives have opposite signs, the first positive. Thus $\chi^\prime>0$.
\ese
\end{proof}

\paragraph{Rescaling and choice of Gevrey order.}

We can prescribe the radius by choosing a cutoff of slightly lower Gevrey order.

\begin{corollary}[Gevrey cutoffs at a prescribed radius]\label{cor--adme-Gevrey-cutoff}
For every $s>1$ and $1<s_0<s$, one can choose a cutoff of Gevrey order $s_0$ satisfying~\eqref{cutoff-chi} with $\|\chi^{(k)}\|_\infty\leq C_{s_0} L_{s_0}^k(k!)^{s_0}$. For every spatial scale $r>0$, Gevrey radius $R>0$, and truncation order $N$, its rescaled pointwise norm satisfies
\be
 \|\chi(\cdot/r)\|_{G^\infty_{s,R|N}}\leq C_{s_0}\sum_{k=0}^N\frac{(RL_{s_0}/r)^k}{(k!)^{s-s_0}}.
\ee
The sum is bounded by $2\exp((s-s_0)(2RL_{s_0}/r)^{1/(s-s_0)})$ for all $N$, including $N=+\infty$.
\end{corollary}

\begin{proof}
We choose $\sigma=1/(s_0-1)$ in~\autoref{lem-cutoff}. Each derivative contributes a factor $r^{-1}$. Summing with weights $R^k/(k!)^s$ and applying the series bound for analytic composition gives the result.
\end{proof}

\section{Higher-order energy estimates}
\label{sec:energy}

\subsection{Higher-order energy estimates with prescribed commutators}
\paragraph{Commutation and the energy norm.}
We commute the symmetric system with the fixed frame $\ehat$ and sum the order-zero energy estimates in truncated Gevrey norms. We identify which commutators the decreasing energy radius absorbs and how the pointwise cutoff affects those we treat as sources. Theorem~\ref{thm:commuted-energy-fixed} below gives the general energy estimate. In Proposition~\ref{prop:independent-growth} below we obtain a growth rate independent of the truncation order and the pointwise cutoff. Propositions~\ref{prop:velocity-cutoff} and~\ref{prop:taub-cutoff} below relate this cutoff to the velocity and the time between successive exits from bounces. Proposition~\ref{prop:finite-passage} also covers a passage interrupted before the next exit. We use the same reference assumptions and symmetric variables as in Section~\ref{sec:linearized-energy}. We allow prescribed sources in the linearized evolution and Einstein constraint equations, keeping the algebraic Iwasawa and commutator constraints homogeneous. We denote the contribution of the prescribed sources to~\eqref{eq:energy-array} by $S$ as in~\eqref{eq:energy-source-array}. The factor $\mathcal C_0(\overline t)\geq1$ compares the symmetric and weighted \STabLe{} variables at order zero (see~\autoref{lem:energy-stable-conversion} below). We collect the commutators from evolution and conversion on $[\underline t,\overline t]$ in $\mathscr R_N(\underline t,\overline t)$, defined in~\eqref{eq:energy-commutator-package} below. For a family $(H_I)_{|I|\leq N}$ indexed by ordered multi-indices, we define its \niceword{Gevrey-weighted $L^2$ norm} by
\be
 \|(H_I)\|_{s,R|N}=\Big(\sum_{j=0}^N\sum_{|I|=j}\frac{R^{2j}}{(j!)^{2s}}\|H_I\|_2^2\Big)^{1/2}.
\ee
We apply the weights of~\eqref{eq:truncated-Gevrey-norms} directly to $H_I$ without differentiating it again. In particular, $\|(\ehat_I Y)\|_{s,R|N}=\|Y\|_{G^2_{s,R|N}}$.

\paragraph{The higher-order energy estimate.}
We use $R_\infty$ for the pointwise Gevrey bounds on the reference solution. We first estimate the variation, the normalized source and the commutators at a general radius $R$. In the energy application we take $R=R_2$ as in~\eqref{R2-val}.
\begin{theorem}[Sobolev and Gevrey energy estimates with sources and commutators]\label{thm:commuted-energy-fixed}
On a pointed rolling development in the billiard-time gauge, assume the rolling bounds at order two~\eqref{equa-allbounds}, the remaining hypotheses of~\autoref{prop:basic-bounds-timelike} (initial data and smallness of $\Phi_{2,\mathrm{rel}}$ in~\eqref{eq:relative-wall-factor}) and the relative error bound at order two~\eqref{eq:energy-scale-small} (subdominant terms relative to $\vbtot^2$). Consider a solution $(\vS',\vT',\va',\vb',\ve')$ of the linearized Einstein equations with prescribed sources (combined in $S$ as in~\eqref{eq:energy-source-array}), satisfying the linearized Iwasawa and commutator constraints. Fix $s>1$, a positive nonincreasing $C^1$ radius $R(t)$, and an integer $N\geq0$ for which the displayed quantities are defined. Fix the reference weights and the differentiating frames before taking the variation. For any two times $t_0\leq {\underline t}\leq {\overline t}$ in the development, one has
\bel{eq:linear-energy-STabLe-estimate}
\aligned
&\Bigl\|e^{\va^i-\va^j}\vS'_i{}^j,\ e^{\va^i+\va^j-\va^k-\vatot}\vT'^k{}_{ij},\ \va',\ \vb',\ \ehat^{*k}(\ve'_j),\ e^{\va^i-\vatot}\ve_i(\va'),\ e^{\va^i+\va^j-\va^k-\vatot}\ve_i(\ehat^{*k}(\ve'_j))\Bigr\|_{G^2_{s,R({\overline t})|N}}\\
&{\leq}\; \mathcal C_0({\overline t})\Big(e^{C_{\rm lin}\int_{\underline t}^{\overline t}\beta(u)\,du}\mathcal C_0({\underline t})\varepsilon_N({\underline t})
+\int_{\underline t}^{\overline t} e^{C_{\rm lin}\int_v^{\overline t}\beta(u)\,du}\|S(v)\|_{G^2_{s,R(v)|N}}\,dv\Big)+\mathscr R_N({\underline t},{\overline t}).
\endaligned
\ee
The symbol $\varepsilon_N({\underline t})$ denotes the same norm at time ${\underline t}$ with radius $R({\underline t})$. Here $\beta(t)=\sup_{\Mcal_t}\vbtot$ and $C_{\rm lin}$ is the linear growth coefficient~\eqref{Cen-value}. The norm on the left is evaluated at ${\overline t}$ and is the quadratic sum over the indicated components. All norms and commutators use the same radius $R(t)$. The estimate holds also for $N=+\infty$ when the norm at ${\underline t}$, the integrated source norm and the commutator contribution are finite.
\end{theorem}

For finite $N$ this is a Sobolev estimate. We obtain the Gevrey estimate by taking the supremum over $N$ when the right-hand side is uniformly bounded. We may use $R=R_\infty$ if this radius is positive, nonincreasing and of class $C^1$. The cost of differentiating the reference coefficients is then entirely in the commutator term.

\begin{corollary}[Growth of the linearized energy in terms of the volume exponent]\label{cor:linear-energy-uniform}
In addition to the hypotheses of~\autoref{thm:commuted-energy-fixed}, assume $\hsub(t)\gtrsim t^\eta$ and $\Phi_{2,0}(t)\lesssim(2+t)^m$ for some $\eta,m>0$. Then, for any $t_0\leq {\underline t}\leq \overline t$ in the development, the norm on the left of~\eqref{eq:linear-energy-STabLe-estimate} is bounded by
\bel{eq:linear-STabLe-uniform}
 C e^{Ca_*({\overline t})}\Big(\varepsilon_N({\underline t})+\int_{\underline t}^{\overline t}\|S(v)\|_{G^2_{s,R(v)|N}}\,dv\Big)+\mathscr R_N({\underline t},{\overline t}).
\ee
Here $a_*$ is the maximum volume exponent in the energy growth bound~\eqref{std-rolling-en}. The constant depends on the quantitative low-order reference bounds and the fixed geometry, but not on $N$ or the final time.
\end{corollary}
\phantomsection\label{rates:use:9074}

Under the lower power bound on $\hsub$ and the hypotheses of~\autoref{lem:standard-to-pointwise-rolling} through order two, the required polynomial bound on $\Phi_{2,0}$ follows from that lemma. The first term has the volume dependence of~\eqref{std-rolling-en}, with the comparison for the propagated data and sources made precise in~\autoref{prop:independent-growth} below. We keep $\mathscr R_N$ at the prescribed energy radius and distinguish its integral and endpoint contributions in~\autoref{sec:linear-higher-order-estimates}.

\subsection{Spatial commutators and proof of the higher-order energy estimate}
\label{subsec:energy-fixed-frame}
\label{subsec:energy-high-proof}

\paragraph{Ordered spatial derivatives.}
The order-zero energy inequality uses only first- and second-order reference bounds. We now commute the symmetric equations in the fixed frame. We collect the commutators in a single source term. The matrix bound proved in~\autoref{sec:linearized-energy} applies on the full component space. Every derivative falling on $B$ or on a principal vector field is included in the source below. We write $X_k=\sum_m x_k^m\ehat_m$, with $x_k^m=e^{\va^k-\vatot}\ehat^{*m}(\ve_k)$, and $[\ehat_i,\ehat_\ell]=\sum_m\widehat c^m{}_{i\ell}\ehat_m$. Thus $[\ehat_i,X_k]=\sum_m C_{ik}^m\ehat_m$, with $C_{ik}^m=\ehat_i x_k^m+\sum_\ell x_k^\ell\widehat c^m{}_{i\ell}$. For $I=(i_1,\ldots,i_j)$, let $I_{<a}$ and $I_{>a}$ denote its prefix and suffix about position $a$. Since $[\del_t,\ehat_i]=0$, the equation for $\ehat_IY$ has the same principal matrices and an additional source given by the \niceword{evolution commutator formula}
\bel{eq:energy-evolution-commutators}
 \mathfrak C_I \coloneqq [\ehat_I,B]Y-\sum_k A^k[\ehat_I,X_k]Y = [\ehat_I,B]Y-\sum_{a=1}^j\sum_{k,m} A^k \ehat_{I_{<a}}\big(C_{i_a k}^m\ehat_m \ehat_{I_{>a}}Y\big).
\ee
The first commutator is the sum over nonempty subsets of positions assigned to $B$, in the original order. In the second term, assigning $q$ of the preceding positions to $C$ leaves $j-q$ derivatives on $Y$. There are $\sum_{a=q+1}^j\binom{a-1}{q}=\binom j{q+1}$ such choices. Thus no commutator contains $j+1$ derivatives of $Y$. We set $\mathfrak C_\varnothing=0$ and leave the entire family $(\mathfrak C_I)$ unestimated, including terms with just one derivative on a coefficient. The position counts will be useful when the low and high derivatives of the reference solution are treated separately.

\paragraph{Geometric coefficients in the symmetric system.}
To identify the derivatives of the reference solution that enter $[\ehat_I,B]Y$, we collect the coefficients used in the computation of the spatial connection and curvature.

\Needspace{4\baselineskip}
\begin{definition}\label{def:energy-reference-coefficients}
For the reference solution, let $X_i=e^{\va^i-\vatot}\ve_i$ and define $c^i{}_{jk}$ by $[X_j,X_k]=\sum_i c^i{}_{jk}X_i$. The collection of \niceword{first-order geometric coefficients} for this reference solution consists of the scalar functions
\bel{eq:energy-reference-coefficients}
 \vbtot,\quad [\hache\vK]_{ij},\quad X_i\va^j,\quad
 e^{\va^j+\va^k-\va^i-\vatot}\vT^i{}_{jk},\quad c^i{}_{jk},
 \qquad 1\leq i,j,k\leq n.
\ee
One denotes a generic such coefficient by $f$. Here the order is the differential order of~\autoref{def:difford-2}.
\end{definition}

We display the trace $\vbtot=\hache\Tr_g\vK$ separately since it enters the normalization of $Y$. We retain the weighted torsion alongside the structure coefficients for comparison with the \STabLe{} variables.

\begin{lemma}[Differential order of the coefficients in the matrix $B$]\label{lem:energy-coefficient-structure}
Each entry of $B$ is a linear combination, with coefficients depending only on the dimension, of terms
\be
 f,\qquad \vbtot^{-1}X_i f,\qquad \vbtot^{-1} f_1 f_2,
\ee
where $f,f_1,f_2$ are first-order geometric coefficients~\eqref{eq:energy-reference-coefficients}.
There are at most two spatial derivatives of the reference exponents, and at most one spatial derivative of the reference velocities, shears and torsions in this formula. In the order-$N$ evolution commutators, the reference exponents can thus occur through order $N+2$, and the velocities, shears, torsions and frame coefficients through order $N+1$. These derivative counts specify the quantities entering the remainder; they do not impose pointwise bounds at these orders.
\end{lemma}

\begin{proof}
The normalized spatial connection in the proof of~\autoref{lem:energy-scale} is linear in $c$ and $X\log\hache$. Normalized covariant derivatives of $\hache\vK$ and $d\hache$, as well as normalized curvature, involve derivatives $X_i f$ and products $f_1 f_2$ of the first-order geometric coefficients. The equation for $\del_t\vbtot$ there has the same structure. In the first equation of~\eqref{equa-dEABST}, multiplication by $\vbtot$ gives coefficients linear in the first-order geometric coefficients, together with $\del_t\vbtot/\vbtot$. In the remaining two equations each term multiplying $g'$ contains a second-order reference coefficient of the stated form. Substituting $[g']=Y_1/\vbtot$, where $Y_1$ is the first block of $Y$, gives the inverse factor in the lemma. The other terms multiply $[\hache\vK']$, $[F]$ or $[\hache\nabla g']$ with a first-order coefficient. The last of these quantities is a constant linear function of $[F]$ by the contraction identities of the lapse and Ricci calculation. Passing from covariant to normalized component differentiation only adds first-order coefficients. This proves the claimed representation. For this count we express the frame brackets through the torsion identities before differentiating. Thus $X_i c$ differentiates the torsion once and the exponents at most twice. The derivatives of $X_i$ itself involve only first derivatives of the frame and exponents.
\end{proof}

\paragraph{Energy estimate for the commuted equations.}
With the commutators in~\eqref{eq:energy-evolution-commutators}, the equations for $Y_I=\ehat_IY$ read
\be
 \del_tY_I+\sum_k A^k X_kY_I=BY_I+\ehat_I S+\mathfrak C_I.
\ee
In particular, the coefficients of the principal part are unchanged, the boundary flux uses the same matrices, and no differentiated constraint is imposed on $Y_I$. All coefficient derivatives produced by commuting occur in $\mathfrak C_I$. Set
\be
 J_N(Y)^2\coloneqq\sum_{j=1}^N\sum_{|I|=j}\frac{jR^{2j}}{(j!)^{2s}}\|\ehat_IY\|_{L^2}^2.
\ee
The factor $j$ comes from differentiating the squared weight and dividing by two.

\begin{lemma}[Differential inequality for the truncated energy]\label{lem:truncated-energy-inequality}
Under the hypotheses of~\autoref{thm:commuted-energy-fixed}, for every finite $N$ one has
\bel{eq:linear-summed-energy}
\aligned
 \frac12\del_t\|Y\|_{G^2_{s,R|N}}^2-\frac{\dot R}{R}J_N(Y)^2
 \leq{}& C_{\rm lin}\beta\|Y\|_{G^2_{s,R|N}}^2+\|Y\|_{G^2_{s,R|N}}\|S\|_{G^2_{s,R|N}}\\
 &{+}\sum_{j=0}^N\sum_{|I|=j}\frac{R^{2j}}{(j!)^{2s}}\int_{\Mcal_t}\langle\ehat_IY,\mathfrak C_I\rangle\,d\vol_{\ehat}.
\endaligned
\ee
Here $C_{\rm lin}$ is given by~\eqref{Cen-value} and the radius term on the left has a favorable sign.
\end{lemma}

\begin{proof}
For each multi-index $I$, the boundary flux has the same sign as in the proof of~\autoref{prop:linear-energy-pointed}. Indeed, if $\nu$ is the outward $g$-unit conormal, the matrix $\sum_k\nu(X_k)A^k$ has operator norm at most $\hache$, since $X_k/\hache$ form an orthonormal frame and the last two blocks of the matrix are adjoint contractions. Thus $v_\nu<-\hache$ gives the favorable sign for every $Y_I$, without using differentiated constraints or reference coefficient derivatives at the boundary. Moreover, $\operatorname{div}_{d\vol_{\ehat}}X_k=\sum_i D^i{}_{ik}-X_k\log\hache$. Thus $|d|$ is bounded by $C\vbtot$ by~\autoref{lem:energy-scale}, and the order-zero matrix $B$ has the same bound. Using the symmetric part including the divergence correction in~\eqref{Cen-value} gives
\be
 \frac12\del_t\|Y_I\|_{L^2}^2\leq C_{\rm lin}\beta\|Y_I\|_{L^2}^2+\int_{\Mcal_t}\langle Y_I,\ehat_I S+\mathfrak C_I\rangle\,d\vol_{\ehat}.
\ee
Multiplying by $R^{2j}/(j!)^{2s}$ and summing yields~\eqref{eq:linear-summed-energy}, by the product rule in time and Cauchy--Schwarz on the source.
\end{proof}

To prove~\autoref{thm:commuted-energy-fixed}, we drop the favorable radius term in~\eqref{eq:linear-summed-energy} and apply Cauchy--Schwarz to the commutator pairing. Integrating between ${\underline t}$ and ${\overline t}$ yields
\bel{eq:linear-energy-all-orders}
\aligned
 \|Y({\overline t})\|_{G^2_{s,R({\overline t})|N}}
 &\leq e^{C_{\rm lin}\int_{\underline t}^{\overline t}\beta(u)\,du}\|Y({\underline t})\|_{G^2_{s,R({\underline t})|N}}\\
 &\quad+\int_{\underline t}^{\overline t} e^{C_{\rm lin}\int_v^{\overline t}\beta(u)\,du}\big(\|S(v)\|_{G^2_{s,R(v)|N}}+\|(\mathfrak C_I(v))\|_{s,R(v)|N}\big)\,dv.
\endaligned
\ee
At zeros of the norm we use $(\|Y\|_{G^2_{s,R|N}}^2+\epsilon^2)^{1/2}$ and let $\epsilon$ tend to zero. No estimate of the differentiated coefficients of the symmetric system has entered this calculation.

\paragraph{Comparison with the weighted \STabLe{} energy.}
At the initial time we pass from the weighted \STabLe{} variations in~\eqref{eq:linear-energy-STabLe-estimate} to the symmetric variables $Y$. At the final time we reverse this change of variables. We denote the corresponding commutators with $\ehat_I$ by $\mathfrak C_I^{\rm in}$ and $\mathfrak C_I^{\rm out}$, respectively. Each consists of the terms in which at least one derivative falls on a coefficient of the change of variables.

\begin{lemma}[Comparison of the symmetric and weighted energies]\label{lem:energy-stable-conversion}
For variations satisfying the linearized Iwasawa and commutator constraints, let $\mathcal C_0(t)\geq1$ bound the pointwise operator norms of both changes of variables. At every order $N$ and radius $R$, the weighted norm $\varepsilon_N$ of~\eqref{eq:linear-energy-STabLe-estimate} satisfies
\be
 \|Y\|_{G^2_{s,R|N}}\leq \mathcal C_0(t)\varepsilon_N(t)+\|(\mathfrak C_I^{\rm in})\|_{s,R|N},\qquad \varepsilon_N(t)\leq \mathcal C_0(t)\|Y\|_{G^2_{s,R|N}}+\|(\mathfrak C_I^{\rm out})\|_{s,R|N}.
\ee
Under the reference hypotheses of~\autoref{thm:commuted-energy-fixed}, one may take
\be
 \mathcal C_0(t)\leq C(1+(\inf_{\Mcal_t}\vbtot)^{-1})e^{Ca_*(t)}.
\ee
Here $C$ depends on $n,C_0,\Xi_{\ve}$ and the initial supremum of the reference exponents. Under the rate hypotheses of~\autoref{cor:linear-energy-uniform}, this gives $\mathcal C_0(t)\leq C e^{Ca_*(t)}$.
\end{lemma}

\begin{proof}
\bse
We first recall the pointwise algebraic identities; in particular, no comparison between differentiated weights and undifferentiated weights is used. Write $\alpha^i_j=e^{\va^j-\va^i}\xi'^i_j$ for $i<j$ (zero otherwise). The diagonal and off-diagonal entries of $[g']$ are $-2\va'^i$ and $-\alpha^i_j$, respectively. The algebraic identities in~\autoref{lem:linear-kinetic-comparison} and~\autoref{cor:linear-energy-STabLe} express
\be
 \vb'^i,\quad e^{\va^i-\va^j}\vS'_i{}^j,\quad p_k\ve_k(\va'^i),\quad p_k e^{\va^j-\va^i}\ve_k(\xi'^i_j)
\ee
as constant linear combinations of entries of $Y$ and products of the coefficients~\eqref{eq:energy-reference-coefficients} with $[g']$. The weighted torsion variation has the same form by~\eqref{lin-constr}. Here $[g']=\vbtot^{-1}Y_1$, with $Y_1$ the first block of $Y$. The variations $\va'$ and $\xi'$ are recovered from $[g']$, with inverse exponential weights for $\xi'$. For the matrix $P^k_j=\ehat^{*k}(\ve_j)$, the identity $(P^k_j)'=\sum_m P^k_m\xi'^m_j$ also gives
\be
 p_i e^{\va^j-\va^k}\ve_i((P^k_j)') =\sum_m e^{\va^m-\va^k}P^k_m\big(p_i e^{\va^j-\va^m}\ve_i(\xi'^m_j)\big) +\sum_m e^{\va^m-\va^k}(X_i P^k_m)\alpha^m_j .
\ee
This recovers the weighted variations from $Y$. In the reverse direction we use $\xi'=P^{-1}P'$ together with the metric and kinetic identities. In the spatial block, we obtain
\be
 p_i e^{\va^j-\va^m}\ve_i(\xi'^m_j) =\sum_k e^{\va^k-\va^m}(P^{-1})^m_k\big(p_i e^{\va^j-\va^k}\ve_i((P^k_j)')\big) +\sum_k e^{\va^j-\va^m}(X_i(P^{-1})^m_k)(P^k_j)' .
\ee
In the orthonormal frame, the components of the weighted spatial gradient $\hache\nabla g'$ are constant linear combinations of the weighted derivatives of $\va'$ and $\xi'$ and terms involving $[g']$ multiplied by the reference connection coefficients or the spatial derivatives of the exponents. By~\eqref{eq:modified-spatial-gradient} we obtain $[F]$ from these components by taking traces and forming the modified spatial gradient. We have thus recovered $Y$ without differentiating the weighted variations.

To bound both changes of variables at order zero, we use~\autoref{lem:energy-scale} and the rolling bounds at order two~\eqref{equa-allbounds}. In particular $P$ and $P^{-1}$ are bounded at order zero, while
\be
 |X_iP|+|X_i(P^{-1})|\lesssim_{n,\Xi_{\ve}} R_\infty^{-1}(1+M)^{3n/2}e^{-\hsub}\lesssim_{n,C_0,\Xi_{\ve}}\vbtot
\ee
by the relative error bound at order two~\eqref{eq:energy-scale-small} and $R_\infty^{-2}\leq\Phi_{2,0}$, where $R_\infty$ denotes the pointwise radius in~\eqref{equa-allbounds}. The first-order geometric coefficients~\eqref{eq:energy-reference-coefficients} are likewise bounded by $C\vbtot$. By timelikeness and the initial bounds on the exponents, all the exponential multipliers and their inverses are at most $C e^{Ca_*}$. The inverse mass factor satisfies $\vbtot^{-1}\leq (\inf_{\Mcal_t}\vbtot)^{-1}$ and the direct factors $\vbtot$ are bounded by the order-zero rolling bounds~\eqref{equa-some-bounds}. The displayed estimate for $\mathcal C_0$ follows. With a positive initial lower bound, the estimate following~\eqref{eq:rates-ridge} gives $\sup_{\Mcal_t}\vbtot^{-1}=\Obig(2+t)$. Under the rate hypotheses, $a_*\geq\hcomp\gtrsim\hsub\gtrsim(2+t)^\eta$ at late times, so the polynomial factor is absorbed by the exponential. No differentiated multiplier norm has entered this comparison.

Finally, for either change of variables, write $D$ for its matrix and $Z$ for its input. In $\ehat_I(DZ)=D\ehat_I Z+[\ehat_I,D]Z$, the commutator is $\mathfrak C_I^{\rm in}$ for the passage to $Y$ and $\mathfrak C_I^{\rm out}$ for the reverse passage. Taking the weighted square sum gives both estimates at the same radius.
\ese
\end{proof}

\paragraph{Proof of~\autoref{thm:commuted-energy-fixed}.}
We collect the three contributions in the remainder
\bel{eq:energy-commutator-package}
\aligned
 \mathscr R_N({\underline t},{\overline t})
 &\coloneqq\|(\mathfrak C_I^{\rm out}(\overline t))\|_{s,R({\overline t})|N}
 +\mathcal C_0({\overline t})e^{C_{\rm lin}\int_{\underline t}^{\overline t}\beta(u)\,du}\|(\mathfrak C_I^{\rm in}(\underline t))\|_{s,R({\underline t})|N}\\
 &\quad+\mathcal C_0({\overline t})\int_{\underline t}^{\overline t} e^{C_{\rm lin}\int_v^{\overline t}\beta(u)\,du}\|(\mathfrak C_I(v))\|_{s,R(v)|N}\,dv.
\endaligned
\ee
The first two terms account for the changes of variables at the endpoints. The integral contains all evolution commutators. In particular the derivatives of the conversion matrices are not part of the order-zero factor $\mathcal C_0$. Thus $\mathscr R_0=0$ and no new radius occurs. The two comparisons in~\autoref{lem:energy-stable-conversion}, applied at ${\overline t}$ and ${\underline t}$ to~\eqref{eq:linear-energy-all-orders}, give~\eqref{eq:linear-energy-STabLe-estimate}, proving the theorem. The full Gevrey version follows by monotone convergence of the weighted sums, including those defining the remainder.

\begin{proof}[Proof of~\autoref{cor:linear-energy-uniform}]
Under the hypotheses of the corollary, $R_\infty^{-1}\leq\Phi_{2,0}^{1/2}\lesssim(2+t)^{m/2}$. By~\autoref{prop:rolling-spatial-fluctuations}, the oscillation of $\vbtot$ is bounded by $C\deltab R_\infty^{-1}r(t)\lesssim(2+t)^{m/2}e^{-\hsub/2}$, which is integrable since $\hsub\gtrsim(2+t)^\eta$. Thus the growth-factor estimate requires only the prescribed rates and the low-order rolling bounds. Nestedness of the domains permits evaluation at points of $\Mcal_t$ for all earlier times. For each such point, integration of $\del_t\vatot=\vbtot$ bounds the difference between $\int_{t_0}^t\beta(u)\,du$ and $\vatot(t,x)-\vatot(t_0,x)$ by the integral of the spatial oscillation. Taking the supremum limit in $x$ gives
\be
 \Big|\int_{t_0}^t\beta(u)\,du-a_*(t)\Big|\leq C.
\ee
Since $\beta\geq0$, this implies both $a_*({\underline t})\leq a_*({\overline t})+2C$ and $\int_{\underline t}^{\overline t}\beta(u)\,du\leq a_*({\overline t})+C$. The latter bound also controls the source propagator. Using $\mathcal C_0(u)\leq C e^{Ca_*(u)}$ for $u={\underline t},{\overline t}$ from~\autoref{lem:energy-stable-conversion} proves~\eqref{eq:linear-STabLe-uniform}.
\end{proof}

\subsection{Commutators with the spatial vector fields and the energy radius}

\paragraph{Highest derivatives and dominant walls.}
We now separate the contributions to the growth coefficient from those that can be absorbed by varying the radius. We first consider the terms of differential order $N+2$ in the metric variables. In the symmetric system these are the derivatives $X_k\ehat_I Y$ with $|I|=N$. Their pairing gives the flux and the divergence contribution already included in~\eqref{Cen-value}. In~\eqref{eq:energy-evolution-commutators} the largest number of derivatives on $Y$ is $N$.

For a dominant wall $A$, at order $j=|I|\geq1$ the terms in which all derivatives fall on a single occurrence of $C_A$ or $w_A\cdot\va$ in $C_A^2W_A$ are
\be
 2(C_Ae^{-w_A\cdot\va})(e^{-w_A\cdot\va}\ehat_I C_A)-2C_A^2W_A(w_A\cdot\ehat_I\va) .
\ee
Indeed, the two identical factors give the first coefficient, and differentiation of the exponential gives the second. Every other term contains at least two differentiated factors. Since $|C_A|e^{-w_A\cdot\va}\leq\sqrt{\Ucal_{\dom}}\leq\vbtot$, the absolute value of this sum is bounded by
\be
 2\vbtot\big(|e^{-w_A\cdot\va}\ehat_I C_A|+\vbtot|(w_A\cdot\ehat_I\va)|\big).
\ee
There is no factor $j$. For any pair of energy entries $u,v$, a coupling bounded by $2\vbtot |u||v|$ costs at most $\vbtot(|u|^2+|v|^2)$ in the half-energy identity. Since $C_{\rm lin}$ already accounts for $B$, we count only couplings outside $B$ in the source. In particular, replacing $e^{-w_A\cdot\va}\ehat_I C_A$ by $\ehat_I(e^{-w_A\cdot\va}C_A)$ introduces the commutator $-[\ehat_I,e^{-w_A\cdot\va}]C_A$. In particular, this estimate involves no division by a wall coefficient. For the other terms we distinguish three cases.
\bei
\item A derivative on a principal spatial field can cost a factor $j$. We absorb this contribution using the derivative of the radius in~\eqref{eq:linear-summed-energy}.
\item If a single factor exceeds the available pointwise order, we put it in $L^2$ and all the other factors in $L^\infty$. A coefficient already containing two derivatives leaves $\Kmax-2$ differentiations, as in~\autoref{prop:independent-growth} below.
\item For two or more such factors we also need the binomial gain in~\eqref{eq:energy-high-pair}. Step~4 of~\autoref{prop:five-energy} below compares it with the Sobolev cost and the growth of each additional factor, using the cutoff before the exit.
\eei

\paragraph{Growth with the order.}

We use the Gevrey weights of~\eqref{eq:truncated-Gevrey-norms}. For the unknown $Y$ and a collection of coefficients $D$ we write
\be
 y_j=\frac{R^j}{(j!)^s}\Bigl(\sum_{|I|=j}\|\ehat_IY\|_2^2\Bigr)^{1/2},\qquad
 D_q^\infty=\frac{R^q}{(q!)^s}\Bigl(\sum_{|I|=q}\|\ehat_I D\|_{L^\infty}^2\Bigr)^{1/2},
\ee
using the Euclidean norm of the components or the operator norm for matrices. In the following estimate take $D=C=(C_{ik}^m)_{i,k,m}$ from~\eqref{eq:energy-evolution-commutators}, with the Euclidean norm. Let $K$ be any available pointwise cutoff for these coefficients.

\begin{lemma}[Commutators with low derivatives of the spatial vector fields]
In the last term of~\eqref{eq:linear-summed-energy} one has the following \niceword{vector-field commutator estimate}. The absolute contribution of the terms with $q\leq K$ derivatives on $C$ is bounded by
\bel{eq:energy-radius-cost}
 \Big(\sum_{q=0}^{\min(K,N-1)}\frac{C_q^\infty}{q+1}\Big) J_N(Y)^2 .
\ee
The corresponding contribution of $[\ehat_I,B]Y$ with $1\leq q\leq K$ is bounded by
$\sum_{q=1}^{\min(K,N)}B_q^\infty\,\|Y\|_{G^2_{s,R|N}}^2$.
\end{lemma}

The \niceword{radius decay condition} requires that $-\dot R/R$ dominate the coefficient of $J_N(Y)^2$ in~\eqref{eq:energy-radius-cost}. Under this condition the corresponding terms are absorbed at every truncation order. A bound $\sum_{q=1}^K B_q^\infty\leq C_{\rm low}\,\beta$ adds at most $C_{\rm low}$ to $C_{\rm lin}$. In particular, at $q=0$ the vector-field cost is exactly bounded by $C_0^\infty J_N(Y)^2$. The coefficients $C_{ik}^m$ involve one derivative of $x_k^m$, so the available cutoff for this argument must account for that shift.

\begin{proof}
For each choice of positions, Cauchy--Schwarz in $k,m$ and $\|A^k\|_{\rm op}\leq1$ bound the contraction by the product of the Euclidean norms of the components. Summing squares over multi-indices separates the disjoint lists of indices. For the vector fields the coefficient of $y_j C_q^\infty y_{j-q}$ is therefore bounded by
\bse
\be
 \binom j{q+1}\binom jq^{-s}
 =\frac{j-q}{q+1}\binom jq^{1-s},\qquad 0\leq q<j .
\ee
Writing $l=j-q$, we have $l\leq\sqrt{jl}$. For fixed $q$, Cauchy--Schwarz gives
\be
 \sum_{j=q+1}^N\sqrt j\,y_j\sqrt{j-q}\,y_{j-q}\leq J_N(Y)^2.
\ee
\ese
This proves~\eqref{eq:energy-radius-cost}. For $B$ the count is $\binom jq$ and the normalized coefficient is $\binom jq^{1-s}\leq1$. The same argument without the square roots proves the second bound. In particular the factor $(j-q)/(q+1)$ occurs only for the fields and equals $j$ at $q=0$. For a variation with zero prescribed source, put $E_N=\|Y\|_{G^2_{s,R|N}}^2$. If the two coefficient sums in~\eqref{eq:energy-radius-cost} and the following matrix estimate are bounded by $\omega$ and $g$, respectively, through all the orders in the truncation, we obtain
\bel{eq:ibis-balance}
 \tfrac12\del_t E_N
 \leq (C_{\rm lin}\beta+g)E_N+
 \Bigl(\frac{\dot R}{R}+\omega\Bigr)J_N(Y)^2 .
\ee
For $R$ as in~\eqref{R2-val} and integrable $g$, the growth factor for $E_N^{1/2}$ is at most $\exp(C_{\rm lin}\int\beta+\int g)$, uniformly in $N$. With a smaller coefficient cutoff the higher commutators remain in~\eqref{eq:independent-growth}. The two changes of variables in~\eqref{eq:energy-commutator-package} must still be estimated.
\end{proof}

\paragraph{Radius condition for the vector fields.}
Assume the frame bound~\eqref{std-rolling-zero} and the pointwise Gevrey bounds~\eqref{std-rolling-high} at radius $R_\infty$ through $K+1\leq\Kmax(t)$, with the stated amplitudes, and take $R\leq R_\infty$. For $z_k=\va^k-\vatot$ set $L=\max_k\|z_k\|_{\dot{G}^\infty_{s,R|K+1}}$. Under the wall-height condition, $e^{z_k}\leq e^{-\hsub}$ by~\autoref{lem:subdom-brack}. Thus we have
\bse
\be
 \|e^{z_k}\|_{G^\infty_{s,R|K+1}}\leq e^{-\hsub+sL^{1/s}},
 \qquad L\leq(n-1)\deltab t\,R/R_\infty.
\ee
Indeed, the ordered chain rule with $m$ nonempty blocks contributes at most $L^m/(m!)^s$ after extracting the undifferentiated exponential. The multinomial coefficient is at least $m!$ and the ordered blocks carry the factor $1/m!$. Summing uses $\sum_m (L^{m/s}/m!)^s\leq e^{sL^{1/s}}$. The estimate for $L$ uses only derivatives of positive order. Write $P^m_k=\ehat^{*m}(\ve_k)$. The product rule for $x_k^m=e^{z_k}P^m_k$ and the formula for $C_{ik}^m$ then yield
\be
 \sum_{q=0}^K\frac{C_q^\infty}{q+1}
 \leq C_n(1+\Xi_{\ve}+\deltab)e^{-\hsub+sL^{1/s}}
 \Big(\frac{(K+1)^{s-1}}{R}+\|\widehat c\|_{G^\infty_{s,R|K}}\Big).
\ee
\ese
Here the derivative of $x$ uses $\frac{R^q}{(q+1)(q!)^s}=\frac{(q+1)^{s-1}}R\,\frac{R^{q+1}}{((q+1)!)^s}$. The structure coefficients $\widehat c$ belong to the fixed frame. To keep a factor $e^{-\hsub/2}$ it suffices that $sL^{1/s}\leq\hsub/2$. Using the upper bound for $L$ gives the following \niceword{sufficient radius ratio}
\bel{eq:energy-radius-sufficient}
 \frac R{R_\infty}\leq\min\Big(1,\frac{(\hsub/(2s))^s}{(n-1)\deltab t}\Big).
\ee
With~\eqref{eq:ibis-time-rate}, any polynomial times $e^{-\hsub/2}$ is integrable.
A direct estimate of $L$ may allow a larger radius than the sufficient comparison~\eqref{eq:energy-radius-sufficient}.
\phantomsection\label{rates:use:9308}

For $1<s<2$ and $\hsub\log t\lesssim\sqrt t$ as in~\autoref{sec:linear-objectives}, the second entry in the minimum is $\Obig(t^{s/2-1}(\log t)^{-s})$ for fixed $\deltab>0$. It tends to zero. Thus this sufficient condition cannot justify $R=R_\infty$ at late times. It gives no lower bound on the actual commutator cost.

The estimate for the spatial fields determines a rate of decrease. The matrix coefficients will impose a further bound on the size of the radius.

\paragraph{The radius required by the spatial fields.}
Suppose that~\eqref{eq:ibis-time-rate} holds, $R_\infty^{-1}$ is polynomially bounded and the fixed-frame structure coefficients have bounded Gevrey norm at some positive radius. Below this fixed radius take a positive nonincreasing minorant $\underline R$ satisfying~\eqref{eq:energy-radius-sufficient} with $R=\underline R$. We take the running infimum of the upper bounds, or a smaller nonincreasing function with polynomially bounded inverse. On a sufficiently late interval use~\eqref{R2-val}, starting at the left endpoint, with

\bel{eq:energy-polynomial-choice}
 \omega(t)=C\bigl(1+(\Kmax(t)+1)^{s-1}/\underline R(t)\bigr)e^{-\hsub(t)/2}.
\ee
Here and below we can further decrease the minorant within this class before computing $\omega$.

\begin{lemma}[Absorption of commutators by the decrease of the energy radius]
With the pointwise bounds used in~\eqref{eq:energy-radius-sufficient} through $K+1\leq\Kmax(t)$, the contribution in~\eqref{eq:energy-radius-cost} at $R_2$ is bounded by $-(\dot R_2/R_2)J_N(Y)^2$, uniformly in $N$, for $C$ sufficiently large. Moreover $R_2\asymp\underline R$.
\end{lemma}
The integrability of~\eqref{eq:energy-polynomial-choice} must be checked after imposing all the upper bounds on $\underline R$.
\phantomsection\label{rates:use:9331}

\begin{proof}
For both~\eqref{eq:maximum-pointwise-order} and \eqref{eq:smaller-frozen-order}, $\Kmax(t)\lesssim 2+t$. Fix $C$ larger than the constant in the field estimate above, including the fixed frame bound. By integrability, $\exp(\int\omega)$ is arbitrarily close to one on a sufficiently late interval. Thus replacing $\underline R^{-1}$ by $R_2^{-1}$ in that estimate still gives a cost at most $\omega\leq-\dot R_2/R_2$. At jumps the squared weights decrease.
\end{proof}

\paragraph{Growth independent of the pointwise cutoff.}
We also need the positive orders of the matrix coefficients to have at most logarithmic accumulated cost. Write $\beta(t)=\sup_{\Mcal_t}\vbtot$ as in~\autoref{cor:linear-energy-uniform}.

\begin{proposition}[Energy growth with the higher commutators retained as sources]\label{prop:independent-growth}
Assume the hypotheses of~\autoref{cor:linear-energy-uniform} and those on the reference radius and fixed frame preceding~\eqref{eq:energy-polynomial-choice}. Assume~\eqref{std-rolling-high} and the frame bounds in~\eqref{std-rolling-zero} through differential order $K+2\leq\Kmax$. Take $R=R_2$ as above with the additional restriction
\bel{eq:matrix-radius-limit}
 \frac{\underline R(t)}{R_\infty(t)}\bigl(1+\Xi_{\vS}(t)+\beta(t)\Xi_{\va}(t)\bigr)\leq\frac{c}{2+t}
\ee
for $c>0$ sufficiently small, independently of $K,N$. In the evolution and endpoint commutators of~\eqref{eq:energy-commutator-package}, the superscript $>K$ selects the terms with more than $K$ derivatives on the coefficient. With the time-dependent norms of~\eqref{eq:energy-commutator-package}, one has
\bel{eq:independent-growth}
\aligned
 \varepsilon_N(\overline t)&\leq C e^{C_{\rm g}a_*(\overline t)}
 \Big(\varepsilon_N(\underline t)+\|\mathfrak C_{\rm in}^{>K}(\underline t)\|_{s,R(\underline t)|N}\\
 &\qquad+\int_{\underline t}^{\overline t}\big(\|S\|_{G^2_{s,R|N}}+\|\mathfrak C^{>K}\|_{s,R|N}\big)\,dt\Big)
 +\|\mathfrak C_{\rm out}^{>K}(\overline t)\|_{s,R(\overline t)|N}.
\endaligned
\ee
One may take $C_{\rm g}=\sigma_{\rm cv}+\max(\sigma_{\rm cv},C_{\rm lin})$, where $\sigma_{\rm cv}$ controls the exponential factors in the changes between the weighted energy and the symmetric energy at the two endpoints, as specified below. Both constants in~\eqref{eq:independent-growth} are independent of $N,K$ and of the choice of $\Cen$ for fixed reference bounds.
\end{proposition}
The term $1$ in~\eqref{eq:matrix-radius-limit} accounts for inversion of $\vbtot$, since $\inf_{\Mcal_t}\vbtot\gtrsim(2+t)^{-1}$. Only the energy radius is reduced.
\phantomsection\label{rates:use:9358}

\begin{proof}
\noindent\textit{Coefficient bounds.}
Integrating $|\del_t(1/\vbtot)|\lesssim1$ as in~\autoref{subsec:rolling-rates} gives $\beta\gtrsim(2+t)^{-1}$. By~\autoref{cor:linear-energy-uniform} the spatial oscillation is $o((2+t)^{-1})$, so $\inf_{\Mcal_t}\vbtot\gtrsim\beta$. The new restriction on $\underline R$ preserves a polynomially bounded inverse by~\autoref{lem:standard-to-pointwise-rolling}.

At $4R$ every positive order gains at least one factor $4R/R_\infty$. Through $K+1$ for $\vS,\vT,\vb$ and $K+2$ for $\va,P,P^{-1}$, the positive parts of $\vS,\vT,\vb,P,P^{-1}$ and of $\beta\va$ are therefore $\Obig(c/(2+t))$. In particular the positive part of $\va$ is bounded, and that of $\vbtot$ is smaller than its infimum by a fixed factor for small $c$. The geometric series gives a full inverse norm $\Obig(\beta^{-1})$ and positive part $\Obig(\beta^{-2}/(2+t))$.

We now estimate the first-order geometric coefficients of~\autoref{def:energy-reference-coefficients} at radius $2R$ through order $K+1$. For each weighted shear or torsion $e^\psi u$ we obtain
\be
 \|e^\psi u\|_{\dot{G}^\infty_{s,2R|K+1}}\leq C\big(\|e^\psi\|_\infty \|u\|_{\dot{G}^\infty_{s,2R|K+1}}
       +\|e^\psi u\|_\infty \|\psi\|_{\dot{G}^\infty_{s,2R|K+1}}\big)
 \lesssim(2+t)^{-1}.
\ee
Indeed we separate the terms with no derivative on $u$ in the ordered product formula. The relative exponential estimate~\eqref{eq:relative-gevrey-exponential-summed} applies since the positive part of $\psi$ is bounded, $e^\psi\leq1$ and $\|e^\psi u\|_\infty\lesssim\beta$ by~\autoref{lem:energy-scale}. Each coefficient of $X_i$ has full norm $\Obig(e^{-\hsub})$. A fixed derivative from $4R$ to $2R$ or from $2R$ to $R$ costs at most $C_s/R$ and one order. Thus $X_i\va^j$ and $X_i f$ are smaller than any inverse power of $2+t$ through $K+1$ and $K$, respectively. Here we first use the structure formula for $c^i{}_{jk}$ in~\autoref{lem:energy-scale} to obtain the bound for each coefficient at $2R$, then differentiate once more.

Consequently every first-order geometric coefficient has full norm $\Obig(\beta)$ and positive part $\Obig((2+t)^{-1})$ at $2R$ through $K+1$. In $\vbtot^{-1}f_1 f_2$ a derivative of $\vbtot^{-1}$ costs at most $C\beta^{-2}(2+t)^{-1}\beta^2$, and a positive order on either first-order factor costs at most $C\beta^{-1}\beta(2+t)^{-1}$. By~\autoref{lem:energy-coefficient-structure} and the vector-field commutator estimate~\eqref{eq:energy-radius-cost}, we obtain
\bse
\be
 \sum_{q=1}^K B_q^\infty\lesssim(2+t)^{-1},\qquad
 \|C\|_{G^\infty_{s,R|K}}\lesssim (1+R^{-1})e^{-\hsub},
\ee
\be
 \sum_{q=0}^K C_q^\infty/(q+1)\leq-\dot R/R
\ee
\ese
at late times, uniformly in $K,N$. Here $C_{ik}^m=\ehat_i x_k^m+\sum_\ell x_k^\ell\widehat c^m{}_{i\ell}$.

\medskip
\noindent\textit{Integration and comparison of the two energies at the endpoints.}
On the late interval,~\eqref{eq:linear-summed-energy} and~\eqref{eq:energy-radius-cost} give the propagator $C(2+\overline t)^C\exp(C_{\rm lin}\int\beta)$ by integration of $(2+t)^{-1}$. The remaining pairing is bounded by the energy norm times the indexed source norm. At $\underline t$ we bound the norm of the symmetric unknown $Y$ by the weighted energy of the variation and the initial commutator term. At $\overline t$ we use the reverse bound with the final commutator term. For both changes of variables we expand the finite formulas of~\autoref{lem:energy-stable-conversion} into products. Let $\sigma_{\rm cv,0}$ be the largest sum of the $\ell^1$ norms of the exponent vectors in any such product, counting multiplicities. Causality gives $|\va^i|\leq\vatot+C$ from the initial bounds. The same product estimates therefore bound the pointwise norms of both changes of variables through $K$ by $C(2+t)^m e^{\sigma_{\rm cv,0}a_*}$ for some fixed $m$, since these formulas involve at most first derivatives and the inverse already estimated. Take $\sigma_{\rm cv}=\sigma_{\rm cv,0}+1$ to absorb the polynomial at each endpoint, including the factor $(2+\overline t)^C$ at the upper endpoint, since $\log t=o(a_*)$ by~\eqref{eq:ibis-time-rate} and $a_*\geq\hcomp\gtrsim\hsub$. The low coefficient blocks act by convolution on the square-summed integral blocks with norm at most $Ce^{\sigma_{\rm cv}a_*}$ by Young's inequality. Finally the proof of~\autoref{cor:linear-energy-uniform} gives
\be
 \sigma_{\rm cv} a_*(\underline t)+C_{\rm lin}\int_{\underline t}^{\overline t}\beta
 \leq \max(\sigma_{\rm cv},C_{\rm lin})a_*(\overline t)+C .
\ee
Returning to the weighted energy at $\overline t$ introduces the factor $e^{\sigma_{\rm cv}a_*(\overline t)}$, proving~\eqref{eq:independent-growth}.
\end{proof}

\subsection{Gevrey products with one or several high derivatives}

\paragraph{High derivatives of the vector fields.}
For $q>K$ derivatives on $C$ and $l=j-q\geq1$ on $Y$, the normalized multiplier is $l\binom{q+l}{q}^{1-s}/(q+1)$. If $(K+1)(s-1)\geq1$, this is at most one. Indeed,
$\binom{q+l}{q}=\prod_{i=1}^q(1+l/i)\geq(1+l/q)^q$.
Thus whenever the $Y$ factor is estimated pointwise, its low derivatives can be summed against the integral norms of the differentiated coefficient without a factor $N$. More precisely, for $q>K$ and $1\leq l\leq K$, the contribution to the source norm is bounded by
\be
 \|C\|_{G^2_{s,R|N-1}}\,\|Y\|_{\dot{G}^\infty_{s,R|K}}.
\ee
Indeed, $l\geq1$ leaves at most $N-1$ derivatives on $C$, and $l\leq K<q$ gives $l/(q+1)\leq1$ without any restriction on $(s-1)(K+1)$. We sum the translates of the integral blocks against the positive-order pointwise blocks of $Y$. When $l>K$, we keep the factorial gain as shown below.

\paragraph{Products with a single high derivative.}
For a scalar $f$ we write $f_j^p=\frac{R^j}{(j!)^s}(\sum_{|I|=j}\|\ehat_I f\|_p^2)^{1/2}$, $p=2,\infty$. The bounds below also apply to vectors and tensors with Euclidean norms under contractions of norm at most one. For a product of $m$ factors with derivative counts $j_1+\cdots+j_m=j$, the ordered Leibniz rule gives the normalized coefficient
\be
 \frac{j!}{j_1!\cdots j_m!}\Bigl(\frac{j_1!\cdots j_m!}{j!}\Bigr)^s
 =\binom{j}{j_1,\ldots,j_m}^{1-s}.
\ee
If exactly one count exceeds $K$, the norm of the sum of these terms in the weighted square sum through $N$ is at most
\be
 \sum_{i=1}^m\Big(\sum_{j=K+1}^N ((f_i)_j^2)^2\Big)^{1/2}
 \prod_{h\ne i}\|f_h\|_{G^\infty_{s,R|\min(K,N)}} .
\ee
Indeed, for each partition of the multi-index the square sum separates as above. Put the high factor in $L^2$, the others in $L^\infty$, discard the multinomial power bounded by one and apply the triangle inequality in the square sum to each translate of the high sequence. This proves the estimate without an order-dependent constant.

\paragraph{Products with two or more high derivatives.}
We quantify the gain for a pair on the ball $D_r$ in the fixed frame. We apply the scaled Sobolev embedding of~\autoref{lem:Sobolev-embedding}. For $m_{\rm Sob}=1+\lfloor n/2\rfloor$, assume $K\geq m_{\rm Sob}-1$. Let $P_I$ be the sum of terms in $\ehat_I(fg)$ with both derivative counts greater than $K$.
\begin{lemma}[Factorial gain for two factors of high order at the energy radius]
For every $1<\gamma<\log 4$ one has the \niceword{factorial gain estimate}
\bel{eq:energy-high-pair}
 \|(P_I)\|_{s,R|N}\leq
 C_{n,s,\gamma}\,r^{-n/2}(1+r/R)^{m_{\rm Sob}}
 e^{-\gamma(s-1)(K+1)}
 \|f\|_{G^2_{s,R|N}}\|g\|_{G^2_{s,R|N}},
\ee
where the constant also depends on the fixed geometry.
\end{lemma}
\begin{proof}
Take the smaller count $k$ on $f$ and the larger $l$ on $g$, counting ties once. Since $k+m_{\rm Sob}\leq k+l\leq N$,~\autoref{lem:Sobolev-embedding} on each multi-index, followed by square summation, gives
\bse
\be
 f_k^\infty\leq C_n r^{-n/2}\sum_{d=0}^{m_{\rm Sob}}
 (r/R)^d\Big(\frac{(k+d)!}{k!}\Big)^s f_{k+d}^2 .
\ee
The normalized coefficient satisfies
\be
 \binom{k+l}{k}^{1-s}\leq
 \binom{2k}{k}^{1-s}\leq (2k+1)^{s-1}4^{-(s-1)k},
\ee
\ese
since the largest of the coefficients $\binom{2k}{j}$ is at least the average. For fixed $k$, the square sum of the translates $g_{j-k}^2$ is bounded by $\|g\|_{G^2_{s,R|N}}$. Sum over $k>K$ using $f_{k+d}^2\leq\|f\|_{G^2_{s,R|N}}$. After extracting $e^{-\gamma(s-1)(K+1)}$, the remaining series is bounded by
\be
 \sum_{k\geq1}(2k+1)^{s-1}(k+m_{\rm Sob})^{s m_{\rm Sob}}e^{-(\log4-\gamma)(s-1)k}<\infty .
\ee
Interchanging the two factors gives the other half of the sum.
\end{proof}

For a fixed product with $p\geq2$ high factors, leave a largest count in $L^2$ and apply the embedding to each of the other $p-1$ high factors. Removing these counts successively from the multinomial coefficient gives a binomial coefficient at least $\binom{2k}{k}$ at each removal, since the largest count is still present. The same summation gives one copy of the prefactor in~\eqref{eq:energy-high-pair} per removal, the product of the $p$ integral norms and the pointwise norms of the remaining factors. Summing over the choices of high factors and the largest count costs at most $m2^{m-1}$.

\paragraph{High commutators in the evolution and at the endpoints.}
We estimate the three remainders in~\eqref{eq:independent-growth} at the same radius. We take $D=B$ and $Z=Y$ for the matrix in the evolution equation. At either endpoint, $D$ is the matrix of the corresponding change of variables and $Z$ its input, as in the proof of~\autoref{lem:energy-stable-conversion}. Let $H_I$ be the part of $[\ehat_I,D]Z$ with more than $K$ derivatives on $D$. For $m_{\rm Sob}-1\leq K\leq N$ and $1<\gamma<\log4$, we have
\bel{eq:high-matrix-commutator}
\aligned
 \|(H_I)\|_{s,R|N}
 &\leq\Big(\sum_{q=K+1}^N(D_q^2)^2\Big)^{1/2}\|Z\|_{G^\infty_{s,R|K}}\\
 &\quad+C_{n,s,\gamma}r^{-n/2}(1+r/R)^{m_{\rm Sob}} e^{-\gamma(s-1)(K+1)}
 \|D\|_{G^2_{s,R|N}}\|Z\|_{G^2_{s,R|N}} .
\endaligned
\ee
Here we use the Euclidean norms of the components and the blocks defined above. The first term follows by convolution for $l\leq K$ derivatives on $Z$, and the second by~\eqref{eq:energy-high-pair}. It vanishes when $N<2(K+1)$.

For the vector-field contribution we use $D=C$, $Z=Y$, the positive-order seminorm in the first term and truncation $N-1$ on $C$ in that term. The same second term suffices, up to a constant, whenever $(s-1)(K+1)\geq1$. Indeed the extra multiplier $l/(q+1)$ is at most one for $l\leq q$. For $l\geq q>K$ we have
\be
 \frac{\binom{q+l}{q}}{\binom{2q}{q}}
 =\prod_{i=1}^q\frac{l+i}{q+i}\geq\Big(\frac{l+q}{2q}\Big)^q,
 \qquad
 \frac{l}{q+1}\binom{q+l}{q}^{1-s}\leq 2\binom{2q}{q}^{1-s}.
\ee
Since $l\leq q$ already gives $l/(q+1)\leq1$, we can repeat the smaller-count summation with the full exponent $s-1$. We take $K=\min(N,\Kmax-2)$. If $K=N$ the remainders vanish. Otherwise the lower bounds on $K$ hold on sufficiently late bounce intervals. The shift costs only $e^{2\gamma(s-1)}$ per additional high factor. These estimates use derivatives of $Y$ and of the weighted variations only through order $N$. The integral norms of $B$ still involve the additional reference derivatives listed in~\autoref{lem:energy-coefficient-structure}.

\paragraph{The pointwise cutoff in the product estimate.}
For products of unshifted factors we can take $K=\Kmax(t)$. For the differentiated coefficients above the cutoff must instead be lowered by the corresponding derivative shift. With the unshifted cutoff on $[t_{2q},t_{2q+2})$ in the preceding estimate, the cost of one additional high factor of size $e^{\Cen a_*(t)}$ is bounded, up to a fixed constant, by
\be
 r^{-n/2}(1+r/R)^{m_{\rm Sob}}
 \exp\big(\Cen(a_*(t)-\gamma\deltab t_{2q})-2s\gamma\big).
\ee
Indeed, $K+1$ exceeds the argument of the floor in the definition of $\Kmax$. Lowering $K$ by a fixed integer $d$ multiplies this upper bound by $e^{\gamma(s-1)d}$ per additional high factor. This test applies when $K\geq m_{\rm Sob}-1$, with the spatial and Gevrey radii at time $t$.

For a general cutoff $K$ and a fixed shift $d$, the logarithm of the cost per additional high factor is bounded above, up to a constant, by
\bel{eq:shifted-cutoff-cost}
 \Cen a_*(t)-\gamma(s-1)(K-d+1)
 +\frac n2\log^+(1/r)+m_{\rm Sob}\log(1+r/R).
\ee
Here $\gamma<\log4$ is the constant in the product estimate. With logarithmic thickness,~\eqref{eq:passage-size-ridge} gives $a_*(t)=o(K_q^{(s)})$. The same is true of the two logarithmic terms if $R^{-1}$ is polynomial, $r$ is bounded and $\log^+(1/r)=o(K_q^{(s)})$. Thus one keeps a strict exponential gain with the smaller cutoff, uniformly in $N$. The velocity criterion below concerns the original choice~\eqref{eq:maximum-pointwise-order}.

\subsection{The pointwise cutoff between successive bounces}

\paragraph{A velocity criterion for the cutoff.}
We use the energy radius given by~\eqref{R2-val} and~\eqref{eq:energy-polynomial-choice} and the spatial radius $r(t)=3n(1+\Xi_{\ve})\int_t^\infty e^{-(n-1)\hsub(u)}\,du$. Take $1<\gamma<\log4$ and $0<\theta<1-1/\gamma$, so that $\gamma(1-\theta)>1$.

\Needspace{6\baselineskip}
\begin{proposition}[A velocity criterion for the pointwise cutoff]\label{prop:velocity-cutoff}
Assume the hypotheses of~\autoref{cor:linear-energy-uniform},~\autoref{lem:basic-bounds-nb} and~\autoref{prop:basic-bounds-vbinfty} on an infinite sequence of bounces of the reference line $x_*$. Suppose $\hsub\log t\lesssim\sqrt t$ as in~\autoref{subsec:rolling-rates}. Fix $V\in\Chamberred(w)$ with $V_{\rm tot}=1$ and $|V|<1$. If one has the \niceword{velocity criterion} for the pointwise cutoff, namely
\bel{eq:cutoff-velocity-test}
 \limsup_{q\to\infty}
 \frac{(t_{2q+2}-t_{2q})G(-V,\vb(t_{2q},x_*))}{(1-|V|)\deltab t_{2q}}<\log 4 ,
\ee
then for each fixed integer $d\geq0$ the factorial gain estimate~\eqref{eq:energy-high-pair} with $K=\Kmax(t)-d$ absorbs one additional factor of size $e^{\Cen a_*(t)}$, the volume cost and any fixed polynomial in $2+t$. For suitable $\gamma,\theta$ as above the resulting multiplier is $\Obig(e^{-c t_{2q}})$ for some $c>0$, uniformly in $N$ and $t\in[t_{2q},t_{2q+2})$, even with the reduced gain $(1-\theta)(s-1)$.
\end{proposition}
The strict margin in the velocity estimate must hold up to the observation time, including on an unfinished passage.
\phantomsection\label{rates:use:9512}

The criterion allows unbounded ratios of successive times. Indeed, the velocity at the beginning of each interval tends to zero, so bounded ratios imply~\eqref{eq:cutoff-velocity-test} with zero limsup. The same holds whenever the duration is $o(t_{2q}/\vbtot(t_{2q},x_*))$.

\begin{proof}
By~\autoref{prop:basic-bounds-vbinfty} the limiting velocity on the reference line is zero, since a nonzero limit would give a final Kasner epoch. The integrable spatial oscillation of $\vbtot$ established in the proof of~\autoref{cor:linear-energy-uniform} gives $a_*(t_{2q})=o(t_{2q})$ by time averaging. Causality gives $|\vb|\leq\vbtot$. Hence, by~\autoref{lem:basic-bounds-nb}, for $t_{2q}\leq u<t_{2q+2}$, we deduce
\bse
\be
 (1-|V|)\vbtot(u,x_*)\leq G(-V,\vb(u,x_*))\leq G(-V,\vb(t_{2q},x_*)).
\ee
Integrating along the reference line and using the integrable spatial oscillation once more on the nested domains yields
\be
 a_*(t)\leq a_*(t_{2q})+\frac{t-t_{2q}}{1-|V|}G(-V,\vb(t_{2q},x_*))
 +\int_{t_{2q}}^t\operatorname{osc}_{\Mcal_u}\vbtot(u,\cdot)\,du .
\ee
\ese
The last integral is $o(1)$ uniformly in $t$. Choose $1<\gamma<\log4$ and $\theta>0$ so that $\gamma(1-\theta)$ exceeds both one and the limsup in~\eqref{eq:cutoff-velocity-test}. For some $\epsilon>0$ and all sufficiently large $t_{2q}$ we obtain $a_*(t)\leq(\gamma(1-\theta)-\epsilon)\deltab t_{2q}$.

For the volume cost we use~\autoref{prop:basic-bounds-lower-velocity-rolling}, which gives $G(-V,\vb(t_{2q},x_*))\gtrsim {t_{2q}}^{-1}$. Thus~\eqref{eq:cutoff-velocity-test} gives $t_{2q+2}\lesssim {t_{2q}}^2$. Restricting the radius integral to $[t,t+1]$ and using monotonicity yields
\bse
\be
 \log^+(1/r(t))\leq C+(n-1)\hsub(t+1)\lesssim 1+\frac{\sqrt{t+1}}{\log t}=o(t_{2q}).
\ee
Also $\log(1+r/R_2)=\Obig(\log t_{2q})$ by~\eqref{eq:energy-polynomial-choice}. The logarithm of the total multiplier, including any fixed polynomial and the fixed shift $d$, is therefore at most
\be
 \Cen\big(a_*(t)-\gamma(1-\theta)\deltab t_{2q}\big)+o(t_{2q})
 \leq-\epsilon\Cen\deltab t_{2q}+o(t_{2q}).\qedhere
\ee
\ese
\end{proof}

\paragraph{Flight duration and outgoing Kasner direction.}

We test~\eqref{eq:cutoff-velocity-test} by following a contracting wall even when another wall is reached first. In the next two results the bounds needed on the reference line are
\bel{eq:flight-power-consequences}
 \min\bigl(\vatot(t,x_*),t\vbtot(t,x_*)\bigr)\gtrsim (2+t)^{\eta_{\rm c}},
 \qquad \hsub(t)\lesssim(2+t)^{\eta_{\rm c}/2},
 \qquad 0<\eta_{\rm c}<1/2 .
\ee
One sufficient condition is~\eqref{eq:power-cutoff-rates} together with the two compression inequalities. With the common switching levels~\eqref{eq:common-switching}, the second bound holds directly for $\eta_{\rm c}=1/3$. The first then follows from~\eqref{eq:strict-compression} below up to the observation time. For a conclusion on an infinite line we require the estimates on every finite prefix with the same constants. An estimate up to one stopping time gives only the corresponding finite interval conclusion.

\begin{lemma}[A condition on the outgoing velocity for the pointwise cutoff]
Under the hypotheses of~\autoref{prop:velocity-cutoff} preceding~\eqref{eq:cutoff-velocity-test}, assume the free-flight and single-wall estimates of~\autoref{prop:far-wall} and~\autoref{prop:rolling-impulse}, with the power bounds~\eqref{eq:flight-power-consequences}. Assume that $\int_t^\infty\Phi_2(s)\,ds$ decays faster than every inverse power of $t$. If the outgoing velocities satisfy
\be
 \frac{t_{2q}}{\vatot(t_{2q},x_*)}
 \max_B\frac{(-w_B\cdot\vb(t_{2q},x_*))_+}{\vbtot(t_{2q},x_*)}
 \longrightarrow+\infty ,
\ee
then $(t_{2q+2}-t_{2q})\vbtot(t_{2q},x_*)/t_{2q}\to0$ as $q\to\infty$. In particular the original $\Kmax$ suffices for the products of~\autoref{prop:velocity-cutoff}.
\end{lemma}
\phantomsection\label{rates:use:9564}

\begin{proof}
\bse
 We work at $x_*$ and set $v=\vbtot({t_{2q}})$. Choose a maximizing wall $B$ and set $m=-w_B\cdot\vb(t_{2q})$. Since $\vatot({t_{2q}})\gtrsim {t_{2q}}^{\eta_{\rm c}}$ and ${t_{2q}}v\gtrsim {t_{2q}}^{\eta_{\rm c}}$ by~\eqref{eq:flight-power-consequences}, the hypothesis $mt_{2q}/(\vatot({t_{2q}})v)\to\infty$ gives $m\geq {t_{2q}}^{-2}$ eventually. By~\autoref{prop:far-wall}, $w_B\cdot\vb\leq-m/2$ up to $t_{2q+1}$. Nonnegativity of the height and causality give $m(t_{2q+1}-t_{2q})\lesssim \vatot({t_{2q}})$.

Let $A$ be the active wall on $[t_{2q+1},t_{2q+2}]$. If $A\neq B$, the wall formulas give $G(w_B,w_A)\leq0$. Thus the active force can only decrease $w_B\cdot\vb$. The integrated remainder is $o(m)$, so $w_B\cdot\vb\leq-m/3$ throughout the bounce and $m(t_{2q+2}-t_{2q})\lesssim \vatot({t_{2q}})$.

If $A=B$, then $\mu_\diamond\geq m/2$. By~\eqref{hsub-is-big}, $e^{\hstop-2\hsub}\leq1$ at late times. Hence the weighted error~\eqref{eq:accumulated-bounce-defect} satisfies $D_A/\mu_\diamond\leq(2/m+1)\int_{t_{2q}}^\infty\Phi_2(s)\,ds=o(1)$. The height stays between zero and $2\hsub(t_{2q+2})/3$ until exit. Hence~\autoref{prop:rolling-impulse} gives
\be
 m({t_{2q+2}}-{t_{2q}})\lesssim \vatot({t_{2q}})+(1+{t_{2q+2}})^{\eta_{\rm c}/2}.
\ee
For $t_{2q+2}\leq {t_{2q}}^2$ the last term is $\Obig(\vatot({t_{2q}}))$. For $t_{2q+2}>{t_{2q}}^2$ divide by $t_{2q+2}-t_{2q}$ and use $t_{2q}/v\leq {t_{2q}}^2$ to obtain $m{t_{2q}}/v\lesssim \vatot({t_{2q}})+{t_{2q}}^{\eta_{\rm c}}\lesssim \vatot({t_{2q}})$, contrary to the hypothesis. Thus in either case
\be
 \frac{v(t_{2q+2}-t_{2q})}{t_{2q}}\lesssim\frac{\vatot({t_{2q}})v}{mt_{2q}}\longrightarrow0.\qedhere
\ee
\ese
\end{proof}

\paragraph{Nearly tangent flights in the solid billiard.}
Along any subsequence on which $(t_{2q+2}-t_{2q})\vbtot(t_{2q},x_*)/t_{2q}$ stays bounded away from zero, the proof gives
\be
 \max_B\frac{(-w_B\cdot\vb(t_{2q},x_*))_+}{\vbtot(t_{2q},x_*)}
 \lesssim\frac{\vatot(t_{2q},x_*)}{t_{2q}}\longrightarrow0 .
\ee
Indeed, if the bound failed, a further subsequence would satisfy the hypothesis of the lemma. Every limiting normalized direction therefore lies in the closed chamber. In dimension $n=3$ a null limit must then be $(0,0,1)$, since its components are ordered, nonnegative and have sum and squared norm both equal to one.

The same scale occurs in the solid billiard. In dimension $n=3$ take $t_{\rm in}=L^2$, $\va(t_{\rm in})=(L,2L,2L)$ and $\vb(t_{\rm in})=L^{-1}(-u,1+u,u(1+u))/(1+u+u^2)$ with $u=L/c$ for fixed $c>0$. This outgoing velocity is null. Only the gravitational wall contracts and it is reached after $L^2(1+u+u^2)/u$. Thus the duration multiplied by $\vbtot(t_{\rm in})/t_{\rm in}$ tends to $1/c$. This family of individual flights does not establish recurrence of such directions on a single Einstein trajectory.

\paragraph{Excursions towards null edges.}
In dimension $n=3$ the sum $\va^1+\va^2$ measures separation from the Taub ray. Its higher-dimensional counterpart is the Lorentzian pairing with a null edge. The ridge condition bounds this pairing from below, while the forces of all walls containing the edge drop out of its evolution. The argument follows the same reference line beyond the next bounce. For $3\leq n\leq8$ there is only one null edge. In dimension $n=9$ there are two, so we apply the ridge inequality first near the edge approached by the position and then near the one approached by the velocity. This distinction affects the choice of $\Cen$ in the cutoff~\eqref{eq:maximum-pointwise-order}.

\begin{proposition}[Weighted duration between successive exits in spatial dimension $3\leq n\leq 9$]\label{prop:taub-cutoff}
Let $3\leq n\leq9$. Assume the hypotheses of~\autoref{prop:velocity-cutoff} preceding~\eqref{eq:cutoff-velocity-test}, the order-two rolling bounds on the entire future reference line, and the hypotheses of~\autoref{prop:far-wall}, \autoref{prop:rolling-impulse} and~\autoref{prop:rolling-rho-decay}, including its decay assumptions. Assume the power bounds~\eqref{eq:flight-power-consequences}, $\fsub(y)\gtrsim\sqrt y$ for large $y$, and polynomial upper bounds on $\Xi_{\va},\Xi_{\vS},\Xi_{\ve},R_\infty^{-1}$. Then one obtains
\be
 \limsup_{q\to\infty}\frac{(t_{2q+2}-t_{2q})\vbtot(t_{2q},x_*)}{t_{2q}}<\infty .
\ee
This limsup vanishes for $n\leq8$. For $n=9$ it can be positive only along transitions between distinct null edges along which $\vatot(t_{2q},x_*)\asymp t_{2q}^{2/3}$ and $\vbtot(t_{2q},x_*)\asymp t_{2q}^{-2/3}$. In particular it vanishes if $\eta_{\rm c}>1/3$.
\end{proposition}
\phantomsection\label{rates:use:9603}

\begin{proof}
\noindent{\bf 1.} \emph{The limiting null direction.}
We suppress $x_*$ and set $v=\vbtot({t_{2q}})$. Suppose that $v(t_{2q+2}-t_{2q})\geq\epsilon t_{2q}$ along a subsequence for some fixed $\epsilon>0$. At $t_{2q}$ every height is at least $\hsub(t_{2q})/3$ by the exit rule and ridge separation. Hence $p=\vb(t_{2q})/v$ satisfies $1-|p|^2=\Obig({t_{2q}}^{-k})$ for every fixed $k>0$, by~\autoref{lem:squeezing-acceptable} and ${t_{2q}}v\gtrsim_{\eta_{\rm c}} {t_{2q}}^{\eta_{\rm c}}$. The preceding outgoing-direction argument applies since the error tails decay faster than every power. After extraction, $p$ converges to a null vector $L$ in the closed chamber.

By~\autoref{lem:edge-basis} and the proof of~\autoref{prop:chamber-future}, the edges $w^A$ are future causal and any two distinct edges have strictly negative Lorentzian pairing. Thus $L$ is the normalization to total component one of a single edge $w^J$. Indeed $w^n$ is null and $G(w^A,w^A)=A(n-1-A)/(n-1)-2$ for $A<n$, so $J=n$ except for the additional possibility $J=4$ when $n=9$. We set $D=-G(L,\va)$. By duality and the ridge inequality, we obtain
\bse
\be
 D=\sum_{A\ne J}(-G(L,w^A))(w_A\cdot\va)\asymp\sum_{A\ne J}w_A\cdot\va\gtrsim\sqrt{\vatot}.
\ee
Here we used two distinct indices different from $J$. Put $D_0=D(t_{2q})$. For $n\leq8$ every other edge is timelike, so $D_0^2\lesssim\rho^2(t_{2q})\lesssim t_{2q}$. In dimension $n=9$ the two null edges are $w^4$ and $w^9$. We denote the other edge by $w^K$, so $(J,K)=(4,9)$ or $(9,4)$. The timelike coefficients are $\Obig(\sqrt t_{2q})$ by the same expansion. For the remaining coefficient the mixed terms and ridge separation give
\be
 t_{2q}\gtrsim\rho^2(t_{2q})\gtrsim (w_K\cdot\va(t_{2q}))\sum_{A\ne K}w_A\cdot\va(t_{2q})
 \gtrsim (w_K\cdot\va(t_{2q}))\sqrt{\vatot(t_{2q})}\gtrsim (w_K\cdot\va(t_{2q}))^{3/2}.
\ee
Consequently ${t_{2q}}^{\eta_{\rm c}/2}\lesssim D_0\lesssim {t_{2q}}^{2/3}$ in every case. Since $-G(w^A,p)$ is bounded below by a positive constant for $A\ne J$ and is nonnegative for $A=J$, we also have
\be
 vD_0\lesssim-G(\va(t_{2q}),\vb(t_{2q}))=\rho(t_{2q})\del_t\rho(t_{2q})\lesssim1 .
\ee
\ese

\vskip.2cm
\noindent{\bf 2.} \emph{Velocity transverse to the edge.}
Write $\vartheta_q=v(t_{2q+2}-t_{2q})/t_{2q}\geq\epsilon$. For $B\ne J$ use $w_B\cdot\va(t_{2q})\lesssim D_0$ in the preceding flight argument. With $m=(-w_B\cdot\vb(t_{2q}))_+\geq {t_{2q}}^{-2}$ it gives
\bse
\be
 m({t_{2q+2}}-{t_{2q}})\lesssim D_0+(1+{t_{2q+2}})^{\eta_{\rm c}/2}.
\ee
Indeed, the free flight and any bounce against a different wall cost at most $\Obig(D_0/m)$ by the sign of the mixed wall products. For a bounce against $B$ the entrance scale is at least $m/2$ and the duration estimate applies as above. Since $t_{2q+2}=t_{2q}+\vartheta_q t_{2q}/v\lesssim_\epsilon \vartheta_q {t_{2q}}^2$, division by $\vartheta_q t_{2q}$ yields
\be
 (-w_B\cdot p)_+\lesssim_\epsilon\eta,\qquad
 \eta=\frac{D_0}{{\vartheta_q} {t_{2q}}}+{t_{2q}}^{\eta_{\rm c}-1}.
\ee
This includes $m<{t_{2q}}^{-2}$ since ${t_{2q}}v\gtrsim_{\eta_{\rm c}} {t_{2q}}^{\eta_{\rm c}}$. Put $d=-G(L,p)$. The positive coefficients in the formula for $D$ give $|w_B\cdot p|\lesssim d+\eta$ for every $B\ne J$. Since $p$ and $L$ have the same total component, duality gives $|p-L|\lesssim d+\eta$. Therefore we deduce
\be
 2d=|p-L|^2+1-|p|^2\lesssim d^2+\eta^2,\qquad
 0\leq\del_t D(t_{2q})=vd\lesssim v\eta^2 ,
\ee
since $d\to0$. We now show that $D_0\eta^2$ cannot tend to zero along any further subsequence. Suppose otherwise.
\ese

\vskip.2cm
\noindent{\bf 3.} \emph{Control of the pairing with the null direction.}
Fix $M>0$ independently of $t_{2q}$ and work on $I=[t_{2q},t_{2q}+MD_0^2/v]$. Its length is polynomial in $t_{2q}$. Write $U_A=C_A^2W_A$. By~\autoref{lem:squeezing-acceptable}, for each fixed $k$ and uniformly on $I$, we obtain
\bse
\be
 \del_t^2D=-2(w_J\cdot L)U_J+\Obig({t_{2q}}^{-k}),\qquad
 \del_t\vbtot=-2U_1+\Obig({t_{2q}}^{-k}).
\ee
Here the raised gravitational normal has total component $-1$ and the symmetry normals have total component zero. Since $w_J\cdot L>0$ and $\del_t D\geq0$ by causality, integration yields
\be
 0\leq\del_t D\lesssim v\eta^2,\qquad \int_I U_J\,dt\lesssim v\eta^2,\qquad
 D=D_0+\Obig_M(D_0^2\eta^2)=(1+o(1))D_0 .
\ee
Also $\vbtot\leq2v$ and causality gives $|\vb-\vbtot L|^2\leq 2\vbtot\del_t D\lesssim v^2\eta^2$.
\ese

\vskip.2cm
\noindent{\bf 4.} \emph{Time integrals of the potentials of the walls containing the edge.}
We choose a fixed interior vector $H$ with $-G(L,H)=1$. Let $P$ denote the Lorentzian orthogonal projection onto the spacelike complement of $\operatorname{span}(L,H)$ and put $X=P\va$. Then $\va-X-DH$ is proportional to $L$. Since $Pw^J=0$, the edge expansion gives $|X|\lesssim D_0$, while $|\del_t X|\lesssim v\eta$. For $A\ne J$ we have $w_A\cdot X=w_A\cdot\va-D(w_A\cdot H)$. Choose $c>0$ smaller than one quarter of $\min_{A\ne J} w_A\cdot H$. Where $w_A\cdot\va\leq cD_0$ we have $w_A\cdot X\leq-cD_0$, and elsewhere $U_A$ is smaller than every inverse power of $t_{2q}$. Pairing the velocity equation with $X$ therefore gives
\bse
\be
 G(X,\del_t^2X)\leq-2cD_0\sum_{A\ne J}U_A+C D_0 U_J+\Obig_M({t_{2q}}^{-k}).
\ee
Integration by parts bounds the endpoint terms by $\Obig(D_0v\eta)$ and the integral of $G(\del_t X,\del_t X)$ by $\Obig_M(D_0^2v\eta^2)$. Consequently we find
\be
 \int_I\sum_A U_A\,dt\lesssim_M v(\eta+D_0\eta^2)=o(v).
\ee
\ese
Thus $\vbtot=v(1+o(1))$ uniformly on $I$. Fix $C_0$ such that $\vatot\leq C_0D^2$ by the ridge inequality. At the right endpoint, for fixed $M>C_0$, we find
\be
 (M+o(1))D_0^2\leq\vatot(t_{2q}+MD_0^2/v)\leq(C_0+o(1))D_0^2,
\ee
a contradiction.

\vskip.2cm
\noindent{\bf 5.} \emph{Transitions between the two null edges.}
The contradiction in Step~4 yields
\bse
\be
 1\lesssim_\epsilon D_0\eta^2
 \lesssim \frac{D_0^3}{{\vartheta_q}^2{t_{2q}}^2}+{t_{2q}}^{2\eta_{\rm c}-4/3}.
\ee
Thus $\vartheta_q$ is bounded and $D_0\gtrsim_\epsilon {t_{2q}}^{2/3}$. This excludes $n\leq8$. For $n=9$ it forces $w_K\cdot\va(t_{2q})\asymp {t_{2q}}^{2/3}$ and $\sum_{A\ne K}w_A\cdot\va(t_{2q})\lesssim {t_{2q}}^{1/3}$ by the mixed terms. Hence the position normalized by its total component approaches the normalization of $w^K$, while $p$ approaches $L$. Moreover $\rho^2(t_{2q})\gtrsim t_{2q}$. Since $\rho\del_t\rho$ has a limit, time averaging shows that this limit is positive. Finally $\vatot(t_{2q})\asymp {t_{2q}}^{2/3}$ and
\be
 1\lesssim\rho(t_{2q})\del_t\rho(t_{2q})\leq 2\vatot(t_{2q})v,\qquad vD_0\lesssim1 .
\ee
Thus $v\asymp {t_{2q}}^{-2/3}$, which contradicts ${t_{2q}}v\gtrsim_{\eta_{\rm c}} {t_{2q}}^{\eta_{\rm c}}$ if $\eta_{\rm c}>1/3$. Applying the argument to a subsequence realizing the limsup proves the result.
\ese
\end{proof}

\paragraph{Choice of the coefficient in the pointwise cutoff.}
For $n\leq8$ or $\eta_{\rm c}>1/3$,~\eqref{eq:cutoff-velocity-test} follows directly. In the remaining case let $B_*$ denote the finite limsup in~\autoref{prop:taub-cutoff}. By the velocity comparison in~\autoref{prop:velocity-cutoff}, uniformly for $t_{2q}\leq t<t_{2q+2}$, we deduce
\be
 a_*(t)\leq\Bigl(\frac{1+|V|}{1-|V|}B_*+o(1)\Bigr)t_{2q} .
\ee
The proof uses only a polynomial inverse radius here, so the radius of~\autoref{prop:independent-growth} is admissible. Since $t_{2q+2}\lesssim t_{2q}^2$, the logarithmic volume cost is $o(t_{2q})$. For the propagated data and source multiplier in the integrated energy estimate~\eqref{eq:independent-growth}, choose $\Cen\geq C_{\rm lin}$ so that
\be
 \gamma(1-\theta)\Cen\deltab>C_{\rm g}\frac{1+|V|}{1-|V|}B_* .
\ee
The logarithm of the product multiplier is then at most minus the strict gap times $t_{2q}$, up to $o(t_{2q})$, uniformly in $N$. Thus we keep the maximum pointwise order~\eqref{eq:maximum-pointwise-order}. The same conclusion applies to the full right-hand side if the data and integrated sources inside the parentheses are polynomially bounded and the final remainder is polynomially bounded after multiplication by $e^{-C_{\rm g}a_*(\overline t)}$. For a coefficient fixed in advance, the strict inequality above is required for this argument. A common upper bound for $B_*$ controls the asymptotic rate over a family. A uniform starting time also requires uniform control of the approach to this bound.

\paragraph{The cutoff before the next exit.}
For any observation time $t$ in the Kasner epoch starting at $t_{2q}$ or in the following bounce, the weighted duration estimate~\eqref{eq:finite-passage} in~\autoref{prop:finite-passage} gives $\int_{t_0}^t\sup_{\Mcal_u}\vbtot(u,\cdot)\,du\lesssim t_{2q}$ and $\log t\lesssim \log t_{2q}$. Neither estimate requires the next exit to have occurred. As $t_{2q}\to+\infty$, the logarithm of any fixed polynomial factor in $2+t$ is therefore $o(t_{2q})$. We may thus compare the energy growth with the pointwise cutoff~\eqref{eq:maximum-pointwise-order} on incomplete as well as complete passages.

\section{Truncated Gevrey estimates for the source terms}
\label{sec:calculus-rolling}

\subsection{Differential orders of the source terms}

\paragraph{Differential orders of the variations.}
We combine the product and interpolation estimates of~\autoref{sec:Sobolev} with the weighted energy estimates of~\autoref{sec:energy}. We take $D_r=\Mcal_t$ and differentiate in the fixed frame $\ehat$ unless otherwise specified. We retain the differential and bracket orders of~\autoref{def:difford-3}. To recover the derivatives in the pointwise sources from the weighted bounds, we distinguish the \emph{order carried by each variation from that carried by the reference factors}. The variation of the lapse is determined by $\va'$; for the frame variation we use $\xi'^i_j$. The bounds on coefficients after further differentiation are those of~\autoref{subsec:Gevrey-calculus}.

\begin{definition}\label{def--linear-difrd}
Given a \STabLe\ data set~$U$ and tangent field~$U'$, a \niceword{basic linearized variable} is one of $\{\vS'_i{}^j,\vT'^i{}_{jk},\va'^i,\vb'^i,\xi'^i_j\}$. The \niceword{differential order} of a basic linearized variable, and that of any of its spatial derivatives in the moving frame, is defined by
\be
\aligned
\ord(\vS'_i{}^j)&=\ord(\vT'^i{}_{jk})=\ord(\vb'^i)=1,\qquad \ord(\va'^i)=\ord(\xi'^i_j)=0,\\
\ord(\Lcal_{\ve_i}(\nu))&=1+ \ord(\nu).
\endaligned
\ee
One uses the bracket order $\bro$ of~\autoref{def:broord}.
\bei
\item For integers $p,m,l\geq0$, one denotes by $\lin^p_{m;l}$ a finite linear combination with constant coefficients of terms $\omega\pi\nu$, where $\omega$ is a product of wall brackets, $\pi$ is a monomial in the basic variables of the reference solution and their spatial derivatives, and $\nu$ is a basic linearized variable or one of its spatial derivatives, with
\be
\bro(\omega) \geq p, \qquad \ord(\pi) + \ord(\nu) \leq m, \qquad \ord(\nu) \leq l.
\ee
The factors of $\pi$ have positive differential order as in~\autoref{def:difford-3}, except for explicit frame and coframe components of order zero when writing components in a different frame. The metric exponents of order zero enter only through the exponential factors. In contrast, an undifferentiated linearized factor $\nu$ of order zero is allowed.

\item Likewise, $\qua^p_{m;l}$ denotes a finite linear combination with constant coefficients of terms $\omega\pi\nu_1\nu_2$, with $\bro(\omega)\geq p$, $\ord(\pi)+ \ord(\nu_1)+ \ord(\nu_2)\leq m$, and $\ord(\nu_1),\ord(\nu_2)\leq l$.
\eei
One writes $\lin^p_m=\lin^p_{m;m}$ and $\qua^p_m=\qua^p_{m;m}$ when there is no separate restriction on the order of the individual variations.
\end{definition}

\paragraph{Calculus of linear and quadratic terms.}
From now on, we use this notation for components, and we keep explicit any frame (or coframe) factors required for reconstructing tensors.
The following statement is a generalization of~\autoref{lem:calculus-difford}.

\Needspace{4\baselineskip}
\begin{lemma}[Differentiation and products of linear and quadratic terms]\label{lem:calculus-lin}
Given integers $p,m,l,p',m',l'\geq0$ and $1\leq i\leq n$, one has the following rules:
\bel{calculus-linearized}
\aligned
\Lcal_{\ve_i}(\lin^p_{m;l})&\subseteq \lin^p_{m+1;l+1},&
\Lcal_{\ve_i}(\qua^p_{m;l})&\subseteq \qua^p_{m+1;l+1},\\
\term^p_{m;l} \lin^{p'}_{m';l'} &\subseteq \lin^{\max(p,p')}_{m+m';l'},&
\term^p_{m;l} \qua^{p'}_{m';l'} &\subseteq \qua^{\max(p,p')}_{m+m';l'},\\
\lin^p_{m;l} \lin^{p'}_{m';l'} &\subseteq \qua^{\max(p,p')}_{m+m';\max(l,l')}.
\endaligned
\ee
For a scalar component $F$ of a term of class $\term^p_{m;l}$, its linearization $F^\prime=dF(U)[U']$ obeys
\bel{calculus-linearization}
F'\in \lin^p_{m;l}.
\ee
\end{lemma}

\begin{proof}
The product rules follow by adding the differential orders and taking the union of the distinct bracket factors. Writing $\omega=e^{-2z\cdot\va}$, where $z$ is the sum of the corresponding wall forms with their multiplicities, its frame derivative is $-2 \omega z\cdot\ve_i(\va)$, of the \emph{same bracket order} and \emph{one higher differential order}. Applying the Leibniz rule proves the differentiation rules. For scalar components the same differentiation rules hold with $\ehat_i$ in place of $\ve_i$, since $\ehat_i=\sum_j\ve^{*j}(\ehat_i)\ve_j$ and the inverse frame entries are admitted as order-zero coefficients.

For~\eqref{calculus-linearization}, consider a term $\omega F_1\cdots F_k$ of type $\term^p_{m;l}$. The variation of a bracket $\omega$ is $\omega' =-2 \omega z\cdot\va'$ and clearly is of differential order zero in the perturbation. If $F_j = \ve_I(f)$ for $I=(i_1,\ldots,i_q)$ and a scalar basic variable $f$, its perturbation reads
\be
F'_j = \ve_I(f')+ \sum_{a=1}^q\ve_{i_1} \cdots\ve_{i_{a-1}} \Big(\sum_i\xi'^i_{i_a} \ve_i\ve_{i_{a+1}} \cdots\ve_{i_q}(f)\Big).
\ee
For $f= \log\vL=-\vatot$, we have $\ord(f)=0$ and $f'=-\vaptot$. The total order of each term in this formula is at most $q+ \ord(f)$, and the order carried by the perturbation is at most $q+ \ord(f)$ (at most $a-1$ for the terms in the sum). Consequently, the variation of a factor of order at most $l$ does not introduce a factor of higher order.

For the frame and coframe, the variations are $\ve'_j = \smallsum_i\xi'^i_j\ve_i$ and $(\ve^{*i})' =- \smallsum_j\xi'^i_j\ve^{*j}$. We can count the order of their derivatives: in components, each Lie derivative differentiates a component, or multiplies it by a commutator coefficient of order one. Varying a Lie derivative also introduces the contribution $\Lcal_{\ve'_i}$, whose components involve $\xi'$ and its first derivatives. Each such operation costs \emph{at most one differential order}. The undifferentiated frame and coframe components of the reference frame change are coefficients of order zero; their perturbations introduce one factor of $\xi'$ of order zero. The same count for each differentiated component gives at most the differential order of the original factor in the perturbation. This proves~\eqref{calculus-linearization} by the Leibniz rule.
\end{proof}

\subsection{Pointwise estimates of the reference coefficients}

\paragraph{Exponential factors.}
We separate the wall factors from the other factors in each term $\term^p_m$ of the hierarchical Einstein equations. In a product $e^{-2z\cdot\va}\pi$ the one-form $z$ is constant and $\pi$ is a polynomial in the basic variables and their derivatives. This separation preserves the suppression of the subdominant walls.

\begin{lemma}[Truncated Gevrey bounds for the exponential weights]\label{lem:expo-Gev}
For $s>1$, $R>0$, any constant one-form $z$ and truncation order $K\geq0$, one has
\bel{expo-Gevrey-za}
\|e^{-2z\cdot\va}\|_{G^\infty_{s,R|K}} \leq \|e^{-2z\cdot\va}\|_\infty \exp\big(s(2\|z\cdot\va\|_{\dot{G}^\infty_{s,R|K}})^{1/s}\big) \leq \|e^{-2z\cdot\va}\|_\infty \exp\big(C_{s,z}\|\va\|_{G^\infty_{s,R|K}}^{1/s}\big).
\ee
\end{lemma}

\begin{proof}
We apply the relative exponential estimate~\eqref{eq:relative-gevrey-exponential-summed} with $\varphi=-2z\cdot\va$ and $A=2\|z\cdot\va\|_{\dot{G}^\infty_{s,R|K}}$. Multiplication by $\|e^{-2z\cdot\va}\|_\infty$ gives the first inequality in~\eqref{expo-Gevrey-za}. Since $z$ is constant, the triangle inequality and the maximum convention for the vector-valued Gevrey norm give
\be
 \|z\cdot\va\|_{\dot{G}^\infty_{s,R|K}}
 \leq \Big(\sum_i |z_i|\Big)\|\va\|_{G^\infty_{s,R|K}}.
\ee
We thus obtain the second inequality with $C_{s,z}=s(2\sum_i|z_i|)^{1/s}$, independently of $R$ and $K$.
\end{proof}

\paragraph{Differentiated reference variables.}
The following estimates are made at the same radius as the reference bounds. The additional differentiation is accounted for by a shift of truncation and the explicit factorial ratio of~\autoref{lem:diff-Gev}. In particular, the following lemma controls each factor of a polynomial in differentiated basic variables by its own shifted norm. The estimates for products follow by the algebra inequality at order $K$, with no further radius reduction. This also applies to differentiated variation factors.

\begin{lemma}[Spatial derivatives of reference factors in the moving frame]\label{lem:zpi-bound}
Fix $s>1$, $R>0$, and integers $K\geq0$, $q\geq1$. For any scalar component $f$ and any ordered multi-index $I$ of length $q$, one has the \niceword{change of frame estimate}
\bel{eq:frame-derivative-conversion}
 \|\ve_I f\|_{G^\infty_{s,R|K}}
 \leq\Big(n\max_{i,j}\|\ehat^{*i}(\ve_j)\|_{G^\infty_{s,R|K+q-1}}\Big)^q
 \frac{((K+q)!/K!)^s}{R^q}\|f\|_{G^\infty_{s,R|K+q}}.
\ee
 Here $\ehat^{*i}(\ve_j)$ are the coefficients of the moving frame $\ve$ relative to the fixed reference frame $\ehat$. The estimate thus controls $q$ successive moving-frame derivatives in terms of fixed-frame Gevrey norms, at the same radius $R$, of the frame coefficients through order $K+q-1$ and of $f$ through order $K+q$. For derivatives taken in $\ehat$, the frame factor is replaced by one. For $q=0$ one uses the original norm.
\end{lemma}

\begin{proof}
Write $\ve_j=\sum_i\ehat^{*i}(\ve_j)\ehat_i$. At each step $h=0,\ldots,q-1$, the product bound at truncation $K+h$ and~\autoref{lem:diff-Gev} cost at most $n\max_{i,j}\|\ehat^{*i}(\ve_j)\|_{G^\infty_{s,R|K+q-1}}(K+h+1)^s/R$, shifting the truncation by one. Multiplying these factors proves the inequality. The fixed-frame version is precisely~\autoref{lem:diff-Gev}.
\end{proof}

\paragraph{Reference coefficients in the source terms.}
In the source terms under consideration, the factor $e^{-2z\cdot\va}$ collects the wall factors and $\pi$ is a polynomial in the basic variables of the reference solution and their spatial derivatives. These reference factors multiply the variations in the linear and quadratic source terms. We estimate them by combining the preceding two lemmas with the pointwise Gevrey bounds~\eqref{std-rolling-high}.
\begin{proposition}[Gevrey bounds for the reference coefficients in the source terms]\label{prop:zpi-rolling}
Fix $s>1$, $0<R\leq R_\infty$ and $K+m\leq\Kmax(t)$, where $m\geq1$. Suppose that at radius $R_\infty$ through order $K+m$ the pointwise norms of $\vS,\vT$ and $\va$ are bounded respectively by $\Xi_{\vS}\geq1$ and $\Xi_{\va}\geq1$, that of $\vb$ by $\deltab\leq1$, and the pointwise norms of the entries of the frame and inverse frame by a fixed constant. For any constant one-form $z$ and polynomial $\pi$ of total differential order at most $m$, with each factor of positive differential order as in~\autoref{def:difford-3}, one has
\be
 \|e^{-2z\cdot\va}\pi\|_{G^\infty_{s,R|K}}
 \lesssim_{n,s,\pi} \|e^{-2z\cdot\va}\|_\infty
 \exp\big(C_{s,z}((R/R_\infty)\Xi_{\va})^{1/s}\big)
 \max\big(\Xi_{\vS},\Xi_{\va},\Xi_{\va}(K+m)^s/R\big)^m .
\ee
With the bounds~\eqref{std-rolling-high}, the parameters $\Xi_{\vS},\Xi_{\va}$ here bound the truncated Gevrey norms, rather than only their order-zero values. One can take $\Xi_{\vS}=\max(1,\deltab\hder)$ and $\Xi_{\va}=\max(1,\deltab t)$, or increase these amplitudes according to the pointwise bootstrap constants. For each frame and inverse frame entry the order-zero bound~\eqref{std-rolling-zero} and $\|P,P^{-1}\|_{\dot{G}^\infty_{s,R_\infty|K+m}}\leq\deltab$ give the bound $1+\Xi_{\ve}+\deltab$. The constant in the inequality depends also on the fixed frame bound. The estimate applies term by term to $\term^1_m$ and $\term^{\neq A}_m$. Any explicit order-zero frame entries can be included at the cost of the corresponding fixed frame bound.
\end{proposition}

At the pointwise radius itself the exponential factor in this bound need not be small compared with the subdominant suppression. At a \emph{smaller energy radius} the positive-order seminorm gains $R/R_\infty$, as in the sufficient radius ratio~\eqref{eq:energy-radius-sufficient}. This is the reason for distinguishing the two radii without changing the spatial domain. Under~\eqref{eq:matrix-radius-limit} the positive part of the exponent at $R_2$ is bounded. Thus the preceding estimate gives
\be
 \|e^{-2z\cdot\va}\pi\|_{G^\infty_{s,R_2|K}}\lesssim\max\bigl(\Xi_{\vS},\Xi_{\va},\Xi_{\va}(K+m)^s/R_2\bigr)^m\|e^{-2z\cdot\va}\|_\infty,
 \qquad K+m\leq\Kmax(t).
\ee
Thus the \emph{exponential suppression of an inactive wall is preserved} at this energy radius up to the displayed polynomial, with no additional radius reduction. For linear or quadratic terms we multiply this coefficient bound by the norms of the variations. For each ordered multi-index of length $q$,~\autoref{lem:zpi-bound} requires the norm of the corresponding variation through order $K+q$. With one variation factor in $G^2$, the same argument uses the mixed product inequality and the integral version of~\autoref{lem:diff-Gev}.

\begin{proof}
The pointwise norm is nondecreasing in its radius, while the positive-order seminorm at $R$ is at most $R/R_\infty$ times that at $R_\infty$. Apply~\autoref{lem:expo-Gev} to the exponential and~\autoref{lem:zpi-bound} to each differentiated scalar $f$. A factor of reference order one with $q$ derivatives costs at most a constant times $\Xi_{\vS}\max(1,(K+m)^s/R)^q$ since $q+1\leq m$. A factor of reference order zero has $q\geq1$ and costs at most a constant times $\Xi_{\va}\max(1,(K+m)^s/R)^q$. In the first case this is bounded by the maximum in the stated bound to the power $q+1$ and in the second to the power $q$, because both amplitudes are at least one. The total order of the polynomial is at most $m$. Applying the algebra inequality and summing its finitely many monomials proves the result.
\end{proof}

\subsection{Recovery from the weighted energy}

\paragraph{Control of the unweighted variables and their derivatives.}
The energy~\eqref{eq:rolling-Gevrey-energy} controls the derivatives of the complete weighted products in~\eqref{eq:rolling-Gevrey-energy-correct}. At Gevrey order zero, before applying any additional spatial derivatives, the principal energy density $\Pcallin^0$ of~\autoref{sec:linearized-energy} controls the following unweighted quadratic expression at every point of the spatial slice~$\Mcal_t$
\be
 \sum_i|\vb'^i|^2+\sum_{i,j}|\vS'_i{}^j|^2+\sum_{i,k}|\ve_k(\va'^i)|^2+\sum_{i,j,k}|\ve_k(\xi'^i_j)|^2
 \leq 2e^{2(n+3)\Xi_{\va}}\Pcallin^0.
\ee
The sums over shear and frame entries are restricted to their independent entries. Indeed, each inverse weight in the square root of the density is at most $e^{(n+3)\Xi_{\va}}$ and the smallest numerical weight in $\Pcallin^0$ is $1/2$. For spatial derivatives of order at least one, we apply the following product estimate to each scalar component of both energies. We collect terms with more than $K$ derivatives on the inverse weight $e^{-\varphi}$ in $H_I$ and estimate them at the energy radius in~\autoref{prop:inverse-all-orders} below.

\begin{lemma}[Gevrey bounds for derivatives of a weighted variable]\label{lem:recovery-weighted-derivatives}
Let $\varphi$ be a real-valued scalar weight exponent, $g=e^\varphi f$, and $s>1$. For any $R>0$, integers $N\geq0$, $0\leq K\leq N$, one has
\bse
\be
\Big(\sum_{j=0}^N\sum_{|I|=j}\frac{R^{2j}}{(j!)^{2s}}\|e^\varphi\ehat_I f\|_2^2\Big)^{1/2}
\leq \exp\Big(\min\big(\|\varphi\|_{\dot{G}^\infty_{s,R|K}},s\|\varphi\|_{\dot{G}^\infty_{s,R|K}}^{1/s}\big)\Big)\|g\|_{G^2_{s,R|N}}+\|(H_I)\|_{s,R|N},
\ee
and
\be
H_I=\sum_{\substack{I=I_1\sqcup I_2\\|I_1|>K}}e^\varphi\ehat_{I_1}(e^{-\varphi})\ehat_{I_2}g .
\ee
\ese
 Here $\|(H_I)\|_{s,R|N}$ denotes the Gevrey-weighted $L^2$ norm of the indexed family $(H_I)_{|I|\leq N}$, as defined in~\autoref{sec:energy}. For $K=N$ the remainder vanishes. The unweighted norm $\|f\|_{G^2_{s,R|N}}$ is bounded by the same right-hand side multiplied by $\|e^{-\varphi}\|_\infty$.
\end{lemma}

\begin{proof}
Apply the ordered Leibniz rule to $f=e^{-\varphi}g$ and multiply by $e^\varphi$. The terms with $|I_1|\leq K$ are bounded by convolution of the relative derivatives of $e^{-\varphi}$ with the integral derivative sequence of $g$. The relative exponential estimate~\eqref{eq:relative-gevrey-exponential-summed} bounds their coefficient sum by the exponential multiplier in the statement. This is the mixed product argument of~\autoref{subsec:Gevrey-calculus}, restricted to those terms. The remaining terms are exactly $H_I$. For the unweighted norm, take the supremum of $e^{-\varphi}$ after this calculation.
\end{proof}

For each contribution to the energy in~\eqref{eq:rolling-Gevrey-energy-correct}, $\varphi$ is a fixed linear combination of components of $\va$. The inverse weight is bounded by $e^{(n+3)\Xi_{\va}}$. With $R=R_2\leq R_\infty$ and $K\leq\Kmax(t)$, the exponent seminorm in the lemma is bounded by $(n+3)\Xi_{\va}R_2/R_\infty$ with the pointwise amplitude $\Xi_{\va}$ of~\autoref{prop:zpi-rolling}. The resulting multiplier is independent of $N$. More explicitly, on taking $f$ to range over the scalar components before weighting and $H_I(f)$ to denote the remainder of~\autoref{lem:recovery-weighted-derivatives} for each of those entries, we obtain
\be
\aligned
 \Big(\sum_f\|f\|_{G^2_{s,R_2|N}}^2\Big)^{1/2}
 &\leq e^{(n+3)\Xi_{\va}}\biggl(\exp\Big(s\big((n+3)\Xi_{\va}R_2/R_\infty\big)^{1/s}\Big)\mathcal E_{s,R_2|N}(t;V)^{1/2}\\
 &\qquad\qquad\qquad+\Big(\sum_f\|(H_I(f))\|_{s,R_2|N}^2\Big)^{1/2}\biggr).
\endaligned
\ee
Here the same amplitude convention as in the pointwise Gevrey bounds~\eqref{std-rolling-high} is used, and $V$ is the solution or its variation as in~\eqref{eq:rolling-Gevrey-energy}. The terms above the pointwise cutoff must be treated as conversion commutators, as in~\eqref{eq:energy-commutator-package}; they are not bounded by the lower-order pointwise hypotheses. For normalized squared integral norms one multiplies by $\vol_{\ehat}(D_r)^{-1}\leq\widehat C_1r^{-n}$. For fixed $K$, the full Gevrey inequality follows by monotone convergence whenever the energy and remainder norm are finite.

\paragraph{Recovery of one additional spatial derivative.}
For a scalar exponent or frame component (or its variation) $f$, the identity $\ehat_i f=\sum_k\ve^{*k}(\ehat_i)\ve_k f$ converts the gradient to the fixed frame. By the mixed product estimate~\eqref{eq:gevrey-mixed-weighted-product}, we find
\be
 \|f\|_{G^2_{s,R|N+1}}^2\leq\|f\|_2^2+n^3 R^2\max_{i,k}\|\ve^{*k}(\ehat_i)\|_{G^\infty_{s,R|N}}^2\max_k\|\ve_k f\|_{G^2_{s,R|N}}^2 .
\ee
 Grouping the ordered multi-indices of positive length by their last index gives the gradient sums with the extra factor $R^2/(j+1)^{2s}$ at order $j$. We obtain $n^3$ by summing over this index and applying the mixed product estimate to the $n$ terms of each gradient component. The separate zeroth-order bound is $\|f\|_2\leq\vol_{\ehat}(D_r)^{1/2}\|f\|_\infty$. This recovers the additional spatial derivative required by~\autoref{thm:rolling-existence-conditional}, when the indicated coefficients and the unweighted moving-frame gradients are controlled. In finite Sobolev regularity the same ordered Leibniz argument uses the $W^{N,\infty}_{\ehat}$ norm of the inverse frame with a constant depending on $n,N$; the displayed truncated Gevrey estimate gives the dependence on order without this extra constant. At a fixed radius it holds also for the full norms by monotone convergence when the indicated full coefficient bounds are available. For a finite pointwise cutoff $K\leq N$, the corresponding estimate is
\bse
\be
\big(\|f\|_{G^2_{s,R|N+1}}^2-\|f\|_2^2\big)^{1/2}
\leq n^{3/2}R\max_{i,k}\|\ve^{*k}(\ehat_i)\|_{G^\infty_{s,R|K}}
\max_k\|\ve_kf\|_{G^2_{s,R|N}}
+R\big(\sum_i\|(H_{i,I})\|_{s,R|N}^2\big)^{1/2},
\ee
and
\be
H_{i,I}\coloneqq\sum_k\sum_{\substack{I=I_1\sqcup I_2\\|I_1|>K}}\ehat_{I_1}(\ve^{*k}(\ehat_i))\ehat_{I_2}(\ve_kf).
\ee
\ese
Indeed, in the same gradient calculation separate the ordered products according to whether the derivative count on the inverse frame coefficient is at most $K$ or greater than $K$. Apply the truncated mixed product estimate to the first group and the triangle inequality to the second. The remainder is absent for $K=N$; otherwise it is included as a source just as in~\autoref{lem:recovery-weighted-derivatives}.

\paragraph{Recovery of torsion and frame variations.}
Under the commutator constraint and its linearization, we have (cf.~\eqref{lin-constr})
\be
 \vT'^i{}_{jk}=\ve_j(\xi'^i_k)-\ve_k(\xi'^i_j)+\sum_m\big(\xi'^m_k\vT^i{}_{jm}-\xi'^m_j\vT^i{}_{km}-\vT^m{}_{jk}\xi'^i_m\big).
\ee
 For the frame matrix $P^i_j=\ehat^{*i}(\ve_j)$, we have $P'=P\xi'$ and $(P^{-1})'=-\xi'P^{-1}$. The pointwise product estimate at any fixed radius $R$ then yields the following bounds for the torsion variation $\vT'$ and both frame and coframe variations introduced in~\autoref{subsec:linearized-variables-reference}
\be
\aligned
 \|\vT'\|_{G^\infty_{s,R|N}}&\leq2\|\ve(\xi')\|_{G^\infty_{s,R|N}}+3n\|\vT\|_{G^\infty_{s,R|N}}\|\xi'\|_{G^\infty_{s,R|N}}, \\
 \|P',(P^{-1})'\|_{G^\infty_{s,R|N}}&\leq n\max(\|P\|_{G^\infty_{s,R|N}},\|P^{-1}\|_{G^\infty_{s,R|N}})\|\xi'\|_{G^\infty_{s,R|N}}.
\endaligned
\ee
The pointwise norms take the maximum over components. For the mixed estimates we place the variation in $G^2$ and the reference factors in $G^\infty$, summing the squared integral norms over components. In particular, for $p=2,\infty$ the identity $(P^{-1})'=-P^{-1}P'P^{-1}$ gives
\be
 \|(P^{-1})'\|_{G^p_{s,R|N}}
 \leq n^2\|P^{-1}\|_{G^\infty_{s,R|N}}^2\|P'\|_{G^p_{s,R|N}} .
\ee
For $p=\infty$ each matrix multiplication costs at most $n$ by the pointwise product estimate. For $p=2$ the same factor follows from~\eqref{eq:gevrey-mixed-weighted-product} and Cauchy--Schwarz in the contracted index. The radius and truncation are unchanged. Since $(P-\Id)^n=0$, the identity $P^{-1}=\sum_{k=0}^{n-1}(\Id-P)^k$ also gives a polynomial bound at the same radius. We keep the separate estimates of~\eqref{std-rolling-high} to retain their precise amplitudes. Both frame matrices $P$ and $P^{-1}$ occur as reference coefficients. A further moving-frame derivative in the fixed-frame norm costs at most $n\max_{i,j}\|\ehat^{*i}(\ve_j)\|_{G^\infty_{s,R|N}}(N+1)^s/R$ times the norm at truncation $N+1$, by~\autoref{lem:diff-Gev}. The identity $\ve_i(P^{-1})=-P^{-1}(\ve_i P)P^{-1}$ and $\xi'=P^{-1}P'$ give the analogous recovery of the inverse gradient and of the moving-frame variation. The variation of the lapse is given by $\vL'/\vL=-\vaptot$. Separate order-zero bounds for $\va'$ and $\xi'$ are needed when only the energy of their spatial gradients is controlled.

The torsion weight before squaring is $e^{\va^j+\va^k-\va^i-\vatot}$. For the term $\xi'^m_k\vT^i{}_{jm}$ its ratio to the weight on $\vT^i{}_{jm}$ is $e^{\va^k-\va^m}$, and for $\vT^m{}_{jk}\xi'^i_m$ it is $e^{\va^m-\va^i}$. For the second torsion term the ratio is $e^{\va^j-\va^m}$. For the frame gradients, differentiate $P'=P\xi'$ or $\xi'=P^{-1}P'$ along $\ve_i$; comparing the weights $e^{\va^i+\va^j-\va^k-\vatot}$ of the output and the gradient factor gives respectively $e^{\va^m-\va^k}$ and $e^{\va^j-\va^m}$ for the two terms in each matrix product (with $m$ the contracted index). These are the ratios in the spatial blocks of~\autoref{lem:energy-stable-conversion} when the undifferentiated variation is left unweighted. For the inverse frame gradient identity $\ve_i(P^{-1})=-P^{-1}(\ve_iP)P^{-1}$ the ratio, for the gradient component $\ve_i(P^m_l)$ contributing to $\ve_i((P^{-1})^k_j)$, is $e^{\va^j-\va^l+\va^m-\va^k}$. Thus the exponent of each ratio has coefficient sum in absolute value at most~$4$. By~\autoref{lem:expo-Gev}, for instance, we obtain
\be
 \|e^{\va^j-\va^l+\va^m-\va^k}\|_{G^\infty_{s,R|K}}
 \leq e^{4\Xi_{\va}}\exp\Big(s(4\Xi_{\va}R/R_\infty)^{1/s}\Big),\qquad K\leq\Kmax(t),\quad R\leq R_\infty.
\ee
For each single difference we can replace $4$ by~$2$. This gives bounds for all these ratios up to the pointwise cutoff, and includes the actual exponential weights rather than just their order-zero comparison. If the derivatives act on the full weighted products, the ratios must be included among the multipliers in the product estimates; their derivatives cannot be discarded. Alternatively, in norms with weights outside the derivatives they can be compared pointwise and the conversion of~\autoref{lem:recovery-weighted-derivatives} used to pass to the weighted energy~\eqref{eq:rolling-Gevrey-energy-correct}.

\subsection{Interpolation and finite-order products}
\label{subsec:calculus-interpo}

\paragraph{Intermediate derivative bounds.}

On $D_r=\Mcal_t$ we interpolate between the low orders controlled by the rolling and pointwise stability estimates and the high orders recovered from the weighted energy~\eqref{eq:rolling-weighted-L2}. For both the solution and its variations, we keep the shifts in differentiation order derived above and make the powers of $r$ explicit. We differentiate in the fixed frame $\ehat$.

\begin{proposition}[Interpolation for intermediate spatial derivatives on a ball]\label{prop:HN-cham-conseq-1}
Let $f$ be a scalar component of a basic reference or linearized variable of differential order $d\in\{0,1\}$ (cf.~\autoref{def:difford-2} and~\autoref{def--linear-difrd}), and let $m\coloneqq N-d\geq2$. On the whole regular ball $D_r$ of radius $r$, suppose that $f\in H^m(D_r)$ and that $A,B\geq0$ satisfy
\bel{equa-926}
 \|f\|_{L^\infty}\leq A,\qquad \|f\|_{\dot H^m}\leq B.
\ee
In the Gevrey application, one may take $B=(m!)^s R^{-m}\|f\|_{G^2_{s,R|m}}$ and $A=\|f\|_{G^\infty_{s,R|0}}$. If $A>0$, define the dimensionless interpolation parameter $\lambda\coloneqq\max(r(B/(\vol_{\ehat}(D_r)^{1/2}A))^{1/m},m)$. Then the following bounds hold, with $F_{m,j}$ as in~\autoref{lem-Sob-Sob}.
\bei
\item For $0\leq j\leq m$, with $\theta=j/m$ and $p_j=2/\theta$ (including $p_0=+ \infty$), one has
\be
\vol_{\ehat}(D_r)^{-1/p_j}\max_{|I|=j}\|\ehat_I f\|_{L^{p_j}}\leq r^{-j}F_{m,j}A\lambda^j \leq F_{m,j}\big(A^{1-\theta}(\vol_{\ehat}(D_r)^{-1/2}B)^{\theta}+(m/r)^j A\big).
\ee
The same bound holds in the normalized $L^2$ norm. In unnormalized norms the two bounds are multiplied respectively by $\vol_{\ehat}(D_r)^{j/(2m)}$ and $\vol_{\ehat}(D_r)^{1/2}$.
\item With $m_{\rm Sob}=1+ \lfloor n/2 \rfloor$, if $0\leq j\leq m-m_{\rm Sob}$, then
\be
 \max_{|I|=j}\|\ehat_I f\|_{L^\infty} \leq\widehat C_3 F_{m,j+m_{\rm Sob}} A r^{-j}\lambda^{j+m_{\rm Sob}}.
\ee
Here $\widehat C_3$ includes the fixed volume comparison constant.
\eei
When $A=0$, all the differentiated components vanish. At $j=0$ one uses $(\vol_{\ehat}(D_r)^{-1/2}B)^0=1$, including for $B=0$.
\end{proposition}

With the Gevrey choice of $B$ and $A>0$, the parameter in the first estimate takes the explicit form
\be
 \frac{\lambda}{r}=\max\Bigl(\frac{(m!)^{s/m}}{R}\Bigl(\frac{\|f\|_{G^2_{s,R|m}}}{\vol_{\ehat}(D_r)^{1/2}A}\Bigr)^{1/m},\frac{m}{r}\Bigr).
\ee
Here $(m!)^{s/m}\leq m^s$, and $\vol_{\ehat}(D_r)^{-1/(2m)}\leq\widehat C_1^{1/(2m)}r^{-n/(2m)}$. For the reference variables the zeroth-order bound comes from the order-zero rolling bounds~\eqref{equa-some-bounds} and the identity $\tL=1$ in the billiard-time gauge. For the variations it will be established in~\autoref{sec:linearized-return-maps}. In particular, if $A(t)\leq C(1+t)^\alpha$ and $\vol_{\ehat}(\Mcal_t)^{-1/2}B(t)\leq C(1+t)^\beta$ with $\beta\geq\alpha$, the mixed contribution to the normalized intermediate integral norm grows at most as $(1+t)^{\alpha+ \theta(\beta-\alpha)}$ for fixed $m,j$.

\begin{proof}
The first estimate follows from the bound in Step 4 of the proof of~\autoref{lem:bounded-sobolev-whole}: its normalization uses $X_0$ and $X_m$, which can be replaced by the upper bounds $A$ and $\vol_{\ehat}(D_r)^{-1/2}B$. Indeed, the recurrence starts with $X_0/A\leq1$ and the chosen $\lambda$ makes the normalized last term at most one. The resulting bound is $r^{-j}F_{m,j}A\lambda^j$. H\"older's inequality on the normalized volume measure gives the $L^2$ assertion. At $j=0,m$ we use the given bounds. The scaled Sobolev embedding of~\autoref{lem:Sobolev-embedding} applied to each derivative of length $j$ gives the maximum of $r^k\vol_{\ehat}(D_r)^{-1/2}\|\ehat_J\ehat_I f\|_{L^2}$ for $|J|=k\leq m_{\rm Sob}$. Since $\lambda\geq m\geq2$ and $F_{m,j+k}\leq F_{m,j+m_{\rm Sob}}$ for $k\leq m_{\rm Sob}$, this is bounded by $F_{m,j+m_{\rm Sob}}A r^{-j}\lambda^{j+m_{\rm Sob}}$, which establishes the second estimate.
\end{proof}\par

\paragraph{Bounds for products of differentiated variables.}

For a term $\omega\pi\nu$ or $\omega\pi\nu_1\nu_2$ in~\autoref{def--linear-difrd}, we estimate the wall factor separately from the other factors. If $\pi$ involves only derivatives of the reference variables covered by the rolling conditions, its sup-norm is bounded by a polynomial in the given rolling parameters. The undifferentiated frame coefficients are bounded by the order-zero rolling bounds~\eqref{equa-some-bounds}. In particular, for $1\leq q\leq+ \infty$ we have
\be
 \|\omega\pi\nu\|_{L^q} \leq\|\omega\|_{L^\infty} \|\pi\|_{L^\infty} \|\nu\|_{L^q},\qquad \|\omega\pi\nu_1\nu_2 \|_{L^1} \leq\|\omega\|_{L^\infty} \|\pi\|_{L^\infty} \|\nu_1\|_{L^2} \|\nu_2 \|_{L^2}.
\ee
At higher orders, we use the intermediate $2/\theta_\nu$ estimates for every differentiated factor, including the sup-norm when $j_\nu=0$. H\"older's inequality for the normalized volume measure, whose total mass is one, immediately yields the following corollary; the condition on the exponents specifies the permitted distribution of derivatives among the factors.

\begin{corollary}[Weighted products of intermediate derivatives]
For a product $\omega\prod_{\nu=1}^k\ehat_{I_\nu}(f_\nu)$ with $\omega\in L^\infty(D_r)$, suppose each $f_\nu$ satisfies the hypotheses of~\autoref{prop:HN-cham-conseq-1}, and put $m_\nu=N-d_\nu$, $j_\nu=|I_\nu|\leq m_\nu$, $\theta_\nu=j_\nu/m_\nu$. For $1\leq q\leq+ \infty$ with $\sum_\nu\theta_\nu/2 \leq 1/q$, one has
\be
 \vol_{\ehat}(D_r)^{-1/q}\Big\|\omega\prod_{\nu=1}^k\ehat_{I_\nu}(f_\nu)\Big\|_{L^q} \leq\|\omega\|_{L^\infty}\,r^{-\sum_\nu j_\nu}\prod_{\nu=1}^k F_{m_\nu,j_\nu} A_\nu\lambda_\nu^{j_\nu},
\ee
where $A_\nu,\lambda_\nu$ are given by the preceding proposition. For zero $A_\nu$ the product vanishes. In unnormalized norms the bound is multiplied by $\vol_{\ehat}(D_r)^{1/q}$.
\end{corollary}\par

The factor $r^{-\sum_\nu j_\nu}$ separates the spatial scale from the interpolation parameters. The factorial factor satisfies
\be
 \prod_{\nu=1}^k F_{m_\nu,j_\nu}\leq(\widehat C_4 N)^{\sum_\nu j_\nu}.
\ee
For $q=2$ the sufficient total differential budget is $\sum_\nu j_\nu\leq N-1$, and for $q=1$ it is $\sum_\nu j_\nu\leq2(N-1)$, since $m_\nu\geq N-1$. The order of each differentiated factor and their total differential order are specified by $\lin^p_{m;l}$ and $\qua^p_{m;l}$. We use this interpolation at fixed Sobolev order. When $N$ increases, the factor $(\widehat C_4 N)^{\sum j_\nu}$ need not be absorbed by the available factorial weights. In the proof of~\autoref{prop:five-energy} below we instead distribute the derivatives by the ordered product rule and keep the multinomial coefficient to the power $1-s$.

\subsection{Gevrey products and the pointwise cutoff}
\paragraph{Gevrey bounds for the source terms.}

The preceding finite-order interpolation estimates control individual differentiated products. For the truncated Gevrey series, the ordered Leibniz coefficients and the mixed product estimates of~\autoref{subsec:Gevrey-calculus} give an alternative without the growing interpolation constants. To make the two types of source terms explicit, we take derivatives in $\ehat$ and fix $R>0$ and $s>1$, using the factorial weights of~\autoref{subsec:truncated-pointwise-gevrey} and~\eqref{eq:truncated-Gevrey-norms}. For a wall factor $\omega=e^\varphi$ and a coefficient $\pi$ controlled in the pointwise Gevrey norm,~\eqref{eq:gevrey-mixed-weighted-product} and~\eqref{eq:weighted-wall-product-Gevrey} give
\bse
\be
 \|\omega\pi\nu\|_{G^2_{s,R|N}}\leq \exp\Big(\min\big(\|\varphi\|_{\dot{G}^\infty_{s,R|N}},s\|\varphi\|_{\dot{G}^\infty_{s,R|N}}^{1/s}\big)\Big)\|\pi\|_{G^\infty_{s,R|N}}\Big(\sum_{j=0}^N\sum_{|I|=j}\frac{R^{2j}}{(j!)^{2s}}\|\omega \ehat_I\nu\|_2^2\Big)^{1/2},
\ee
The coefficient norms and weighted sums must be finite at the indicated orders. In the quadratic terms we can split the weight between the two perturbation factors: let $W_1,W_2>0$ satisfy $W_1W_2=\omega$. Then we obtain
\be
\aligned
 &\Big(\sum_{j=0}^N\sum_{|I|=j}\frac{R^{2j}}{(j!)^{2s}}\|\ehat_I(\omega\pi\nu_1\nu_2)\|_1^2\Big)^{1/2}\\
 &\leq\frac{2\exp\Big(\min\big(\|\varphi\|_{\dot{G}^\infty_{s,R|N}},s\|\varphi\|_{\dot{G}^\infty_{s,R|N}}^{1/s}\big)\Big)}{\sqrt{1-2^{-2(s-1)}}}\|\pi\|_{G^\infty_{s,R|N}}\prod_{\alpha=1}^2\Big(\sum_{j=0}^N\sum_{|I|=j}\frac{R^{2j}}{(j!)^{2s}}\|W_\alpha \ehat_I\nu_\alpha\|_2^2\Big)^{1/2}.
\endaligned
\ee
\ese\par
To prove the quadratic bound, first distribute the derivatives between $\nu_1$ and $\nu_2$. With $X_j,Y_j$ the order-by-order weighted square norms of the two factors, respectively, H\"older's inequality and the ordered Leibniz rule bound the square-summed weighted $L^1$ norm at order $m$ by $\sum_{j=0}^m\binom mj^{1-s}X_jY_{m-j}$. Split this sum at $m/2$. In the first half, $\binom mj^{1-s}\leq2^{-(s-1)j}$; in the second half exchange the factors. Young's inequality and Cauchy--Schwarz give an $\ell^2$ bound by $2(1-2^{-2(s-1)})^{-1/2}\|X\|_{\ell^2}\|Y\|_{\ell^2}$. The remaining derivatives on $\pi$ are estimated by its pointwise norm using convolution, and those on $\omega$ by the relative exponential estimate~\eqref{eq:relative-gevrey-exponential-summed}, keeping $\omega=W_1W_2$ in the two integral norms. This proves both estimates at the same $R$, with constants independent of $N$. If the differentiated factors already use part of the derivative budget, the corresponding truncations must be reduced as dictated by their differential orders; an additional derivative requires the explicit shift of~\autoref{subsec:Gevrey-calculus}, not a bound at unchanged truncation. For the full norms the estimates follow by monotone convergence when the right-hand sides are finite.

\paragraph{Products above the pointwise cutoff.}
For the integral sources it is useful to combine directly the mixed products of~\autoref{sec:Sobolev} and the high-derivative gain of~\autoref{sec:energy}. For $m_{\rm Sob}-1\leq K\leq N$, $m_{\rm Sob}=1+\lfloor n/2\rfloor$, and $1<\gamma<\log4$, they give at the same radius
\be
\aligned
 \|fg\|_{G^2_{s,R|N}}
 &\leq\|f\|_{G^\infty_{s,R|K}}\|g\|_{G^2_{s,R|N}}+\|g\|_{G^\infty_{s,R|K}}\|f\|_{G^2_{s,R|N}}\\
 &\quad+C_{n,s,\gamma}r^{-n/2}(1+r/R)^{m_{\rm Sob}} e^{-\gamma(s-1)(K+1)}\|f\|_{G^2_{s,R|N}}\|g\|_{G^2_{s,R|N}}.
\endaligned
\ee
Indeed, the first two terms estimate the partitions with at least one derivative count at most $K$ by the mixed product argument. The remaining partitions are bounded by the factorial gain estimate~\eqref{eq:energy-high-pair}. This bound allows the smaller pointwise truncation $K$ even for the full Gevrey integral norm. In the energy application choose $R=R_2$ and $K=\min(N,\Kmax-d)$, where $d$ is an upper bound for the extra derivatives already carried by the pointwise factors, assuming $\Kmax\geq d$. If $N<2(K+1)$ there is no high-high term. Otherwise this factorial estimate requires $K\geq m_{\rm Sob}-1$; at smaller cutoffs we must supply extra finite-order pointwise or Sobolev bounds. In particular the cost of a second high integral factor of size $e^{\Cen a_*(t)}$ is governed by the multiplier $r^{-n/2}(1+r/R_2)^{m_{\rm Sob}} e^{\Cen a_*(t)-\gamma(s-1)(K+1)}$, as quantified in~\autoref{sec:energy}.

For the energy weights in~\eqref{eq:rolling-Gevrey-energy-correct}, we first write the quadratic source as
\be
 \omega\pi\nu_1\nu_2
 =\frac{\omega\pi}{W_1W_2}(W_1\nu_1)(W_2\nu_2).
\ee
We apply the ordered Leibniz rule to these three factors at $R_2$. With at most one derivative count above $K$, we put that factor in $L^2$ and the others in $L^\infty$. If all counts are at most $K$, we put either weighted input in $L^2$. With two or three counts above $K$, we gain respectively one or two copies of the prefactor in~\eqref{eq:energy-high-pair} by the multinomial argument of~\autoref{sec:energy}. This requires an integral estimate for the coefficient ratio whenever its own count exceeds $K$. For a linear source the same argument applies to $(\omega\pi/\sigma)(\sigma\nu)$.

The integral blocks here contain $\ehat_I(W_\alpha\nu_\alpha)$. For $W_\alpha=e^\varphi$ and $g=W_\alpha\nu_\alpha$, we recover $W_\alpha\ehat_I\nu_\alpha$ by applying~\autoref{lem:recovery-weighted-derivatives} to $e^{-\varphi}g$. Its remainder is exactly $e^\varphi$ times the part of $[\ehat_I,e^{-\varphi}]g$ with more than $K$ derivatives on the inverse weight. Thus~\eqref{eq:high-matrix-commutator} with $D=e^{-\varphi}$ and $Z=g$ bounds this remainder at the cost of the additional factor $\|e^\varphi\|_\infty$. For the term with at most $K$ derivatives on $g$, we can keep $e^\varphi$ inside the integral blocks of $D$ instead, since the convolution argument places these blocks in $L^2$. When both counts exceed $K$, we estimate the product directly by expanding $e^\varphi\ehat_I(e^{-\varphi}g)$ in~\autoref{prop:inverse-all-orders} below.\par

\paragraph{Weights and derivative shifts in the energy.}
We write $p_i=e^{\va^i-\vatot}$ as in~\autoref{sec:linearized-energy} and $P^k_j=\ehat^{*k}(\ve_j)$. For a term with scalar coefficient $\omega\pi$, the coefficient multiplying the weighted input is $\omega\pi$ times the output weight divided by the input weight. The following table gives the output weights and the number of derivatives already applied to the displayed basic variable before commutation:
\be
\begin{array}{c|ccccc}
 &\vb^i&\vS_i{}^j&\vT^k{}_{ij}&\ve_i(\va^j)&\ve_i(P^k_j)\\ \hline
 \text{weight}&1&e^{\va^i-\va^j}&p_i e^{\va^j-\va^k}&p_i&p_i e^{\va^j-\va^k}\\
 \text{derivatives}&0&0&0&1&1
\end{array}
\ee
All five entries have differential order one. For a product of two weighted inputs we divide by both weights. The coefficient of $C_A^2$ in the dominant velocity equation contains $e^{-2w_A\cdot\va}$, which cancels the two factors $e^{-w_A\cdot\va}$. In the velocity equation the terms $p_i^2\ve_i\ve_i(\va^j)$ and $p_i^2\ve_i(\vT^j{}_{ji})$ both leave $p_i$ in front of the derivative of the weighted input.

For the shear and torsion equations in~\eqref{second-evol}, the corresponding principal coefficients are
\be
\aligned
 \frac{e^{\va^i-\va^j}p_j^2}{p_j}&=p_i,\qquad
 \frac{e^{\va^i-\va^j}p_j^2}{p_i}=p_j,\\
 \frac{e^{\va^i-\va^j}(p_k e^{\va^j-\va^i})^2}{p_k e^{\va^j-\va^i}}&=p_k,\qquad
 \frac{e^{\va^i-\va^j}p_k^2}{p_k e^{\va^i-\va^j}}=p_k,\\
 \frac{p_i e^{\va^j-\va^k}e^{2(\va^k-\va^j)}}{e^{\va^k-\va^j}}&=p_i .
\endaligned
\ee
The last identity applies to $\ve_i(\vS_k{}^j)$, with $i,j$ exchanged for the other term. In differentiating a weighted input we also include the lower-order term from $\sigma\ve_i f=\ve_i(\sigma f)-(\ve_i\log\sigma)\sigma f$.

For the exponent gradient the equation $\del_t\va^j=\vb^j$ gives $p_i\ve_i(\vb^j)$. For the frame gradient the derivative of $\del_t P^k_j=\sum_{m<j}P^k_m e^{2(\va^m-\va^j)}\vS_m{}^j$ falling on the shear leaves $p_i e^{\va^m-\va^k}P^k_m$ in front of $\ve_i(e^{\va^m-\va^j}\vS_m{}^j)$. Falling on $P^k_m$ it leaves $e^{\va^m-\va^j}\vS_m{}^j$ multiplying the weighted gradient. Differentiating the exponential and converting the shear derivative together give the same coefficient $p_i e^{\va^m-\va^k}P^k_m$ times the weighted shear and $\ve_i(\va^m-\va^j)$. The time derivative of each weight contributes its logarithmic derivative. In both gradient equations $[\del_t,\ve_i]=\sum_{m<i}e^{2(\va^m-\va^i)}\vS_m{}^i\ve_m$ contributes the weighted shear $e^{\va^m-\va^i}\vS_m{}^i$ after the change of gradient weight.

Thus at commutation order $J$ a principal spatial derivative requires $J+1$ derivatives on a velocity, shear or torsion, and $J+2$ on an exponent or frame component. We use the symmetric system for these principal derivatives. In a pointwise coefficient estimate the corresponding upper limits on $J$ are $\Kmax-1$ and $\Kmax-2$, respectively. For any differentiated input of length $q$ we use the factor $R^{-q}((J+q)!/J!)^s$ and the frame factors of~\autoref{lem:zpi-bound}. The ratios above concern the leading derivatives. In particular $e^{\va^m-\va^k}P^k_m$ can grow for $k<m$ and must be included in the conversion estimates.

In~\autoref{prop:five-energy} below we estimate all five contributions to the energy~\eqref{eq:rolling-Gevrey-energy-correct} of the nonlinear solution. The differentiated curvature and lapse enter the symmetric system~\eqref{eq:transported-energy}. We convert back to the five weights only at the observation time. For a first variation, the undifferentiated matrix $B$ of~\eqref{eq:energy-array} already includes the algebraic couplings of the linearized system.
\par

\paragraph{Wall products and spatial scale losses.}

Let $\omega= \prod_A e^{-2k_Aw_A\cdot\va}$, with integers $k_A\geq0$, and let $p\geq1$ be the number of indices $A$ for which $k_A>0$ (its bracket order, cf.~\autoref{def:broord}) and $k\coloneqq\sum_A k_A$. Under the rolling conditions, at most one dominant bracket exceeds $e^{-2 \hsub}$. By the fundamental rolling conditions~\eqref{std-rolling-fun}, we have
\be
\omega(t,x)\leq \big(\max_A W_A(t,x)\big)\big(1+\max_A W_A(t,x)\big)^{k-p}e^{-2(p-1)\hsub(t)}.
\ee
Indeed, we keep one factor bounded by $\max_A W_A$, choosing the exceptional factor if it occurs, and one factor from each of the other $p-1$ distinct dominant brackets. Those $p-1$ factors are bounded by $e^{-2 \hsub}$, while the remaining $k-p$ factors are bounded by $1+\max_A W_A$. The expression with bracket order zero is the constant $1$. Combining this estimate with the weighted product inequality above gives bounds on each source term on $D_r$. The relative exponential estimate~\eqref{eq:relative-gevrey-exponential-summed} permits this same wall factor to be kept outside the sums of Gevrey derivatives, at the chosen radius, with the coefficient sum specified there. The spatial interpolation losses have a different role. For the power rate $\hsub(t)=c(1+t)^\eta$, $c>0$, $0<\eta<1$, consider the prescribed radius $r(t)=3n(1+\Xi_{\ve})\int_t^\infty e^{-(n-1)\hsub(u)}\,du$ given by~\eqref{mathringR-3-value}. For fixed $j\geq0$ and $p\geq1$, integration by parts or l'H\^opital's rule applied to the ratio of the two decaying functions gives
\be
 r(t)^{-j}e^{-2(p-1)\hsub(t)} \sim\Bigl(\frac{(n-1)c\eta}{3n(1+\Xi_{\ve})}\Bigr)^j(1+t)^{-j(1-\eta)} e^{((n-1)j-2(p-1))\hsub(t)}.
\ee
More quantitatively, for any fixed $0<\varepsilon<1$ and all $t$ beyond a threshold independent of $j$, the upper bound is
\bel{eq:wall-spatial-cost}
 r(t)^{-j}e^{-2(p-1)\hsub(t)} \leq \Bigl(\frac{(n-1)c\eta}{(1-\varepsilon)3n(1+\Xi_{\ve})}\Bigr)^j(1+t)^{-j(1-\eta)} e^{((n-1)j-2(p-1))\hsub(t)},\qquad j\geq0 .
\ee
The $p-1$ suppressed wall factors compensate for the spatial loss if $(n-1)j<2(p-1)$. At equality the decay is polynomial for $j>0$, and above this threshold the upper bound grows exponentially. We therefore keep the weights in differentiated products and use the factorial gain~\eqref{eq:energy-high-pair} for high factors. Under the power rate assumptions, $r(t)$ decays faster than any power, so the polynomial energy radii of~\autoref{prop:independent-growth} keep $\max(1,(r/R_2)^{m_{\rm Sob}})$ bounded in~\autoref{lem:gevrey-algebra-whole}. We account for the volume factor in~\autoref{subsec:exit-orders}.

\section{Local pointwise estimates on Kasner epochs and~bounces}
\label{sec:pointwise-estimates}

\subsection{Slow evolution during Kasner epochs}
\paragraph{The evolution on one interval.}
We estimate the solution and its linearization during a Kasner epoch in~\autoref{prop:linear-far-wall} below. During a bounce we apply the single-wall localization of~\autoref{sec:approximations} on that interval and compare the normal motion with the frozen flow up to any observation time in~\autoref{prop:linear-frozen-flow} below. For a complete bounce,~\autoref{prop:single-wall-endpoints} below gives the reflection law with its errors in the original variables. In~\autoref{sec:linearized-return-maps} we combine these estimates over successive intervals.

\paragraph{Truncated Gevrey bounds for the solution and its linearization.}
We treat all wall terms as sources during a Kasner epoch. During a bounce we retain the active wall $A$ in the reference evolution and treat the other wall terms as sources. We linearize at fixed time and spatial point before taking spatial derivatives. We use the truncated pointwise Gevrey norm of~\autoref{subsec:truncated-pointwise-gevrey}. For $l=1,2$ we let $\nu$ range over the basic variations and their ordered frame derivatives of differential order at most $l$ in~\autoref{def--linear-difrd}. To estimate the solution and its linearization together we set
\bel{eq:local-pair-norm}
 \aligned
 \|f\|_K&=\|f\|_{G^\infty_{s,R|K}},\qquad \|f\|_{K,\eta}=\|f\|_K+\eta\|f'\|_K,\qquad \eta\geq0,\\
 \mathcal V_l(t)&=\max_{\ord(\nu)\leq l}\|\nu\|_{L^\infty(\Mcal_t)},\qquad
 V_K=\|(\va',\xi')\|_{K+2}+\|(\vS',\vT',\vb')\|_{K+1}.
 \endaligned
\ee
Here $K$ is the same upper bound on the number of spatial derivatives for both terms. The auxiliary weight $\eta$ only distinguishes the variation from the solution and is unrelated to the growth exponent in the rolling conditions. In the product estimates of~\autoref{subsec:Gevrey-calculus} we estimate the constant and linear terms separately. Each linear term contains exactly one primed factor.
Thus $\mathcal V_2$ includes two spatial derivatives of $\va',\xi'$ and one of $\vb',\vS',\vT'$. We measure $\ve'$ in the reference metric using~\eqref{equa-some-bounds}.
The bound $V_K$ includes up to $K$ further derivatives in the fixed frame.

\paragraph{Evolution equations in a Kasner epoch.}

The equations of evolution during a Kasner epoch~\eqref{Kasner-epoch-evol} describe slow changes of the shear, torsion, velocity and frame, while the metric exponents follow an approximately affine law. By the linearization rule~\eqref{calculus-linearization}, the corresponding linearized operators satisfy
\be
\aligned
\dSscr_i{}^j &= \del_t\vS'_i{}^j + \lin^1_2, \qquad
& \dTscr^k{}_{ij} &= \del_t\vT'^k{}_{ij} + \lin^1_2,\\
\dAscr^i &= \del_t\va'^i - \vb'^i, \qquad
& \dBscr^i &= \del_t\vb'^i + \lin^1_2, \qquad
& \dEscr_j &= \del_t\ve'_j + \smallsum_i \lin^1_1 \ve_i .
\endaligned
\ee
The last expression includes the variation of the frame vectors multiplying the coefficients. We linearize the frozen solution of~\autoref{def:frozen-Kasner} at fixed entrance time $t_{2q}$. The variations of the frozen shear, torsion, velocity and frame remain constant, while $\va'_{\rm fro}(t,x)=\va'(t_{2q},x)+(t-t_{2q})\vb'(t_{2q},x)$.

\paragraph{Comparison in truncated Gevrey norms.}
For a decreasing Gevrey radius we use its value at the observation time throughout the comparison.

For the discarded terms we use two families of error functions, indexed by the differential order $j=1,2$ and, for the truncated Gevrey bounds, by the additional order $K$. During a Kasner epoch we set
\bel{eq:local-kasner-sources}
\aligned
 \Phi_j^{\mathrm{Kas}}&=C_n\Phi_{j,0}e^{-\hsub/2},\\
 \Phi_{j|K}^{\mathrm{Kas}}&=\exp\Big(-\frac{\hsub}{2}+C_{n,s}\big((R/R_\infty)\Xi_{\va}\big)^{1/s}\Big)
 \max\Big(\Xi_{\vS},\Xi_{\va},\frac{\Xi_{\va}(K+j)^s}{R}\Big)^j.
\endaligned
\ee
We use $j=1$ for the scalar coefficients of the frame equation and $j=2$ for the other evolution equations. The superscripts $\mathrm{Kas}$ and $\mathrm{bou}$ indicate the Kasner and bounce regimes, respectively, and the quantities with a truncation index also depend on the chosen Gevrey radius $R$.

\begin{proposition}[Slow evolution of the solution and its linearization during a Kasner epoch]\label{prop:linear-far-wall}
Let $t_{2q}<t\leq t_{2q+1}$ and $s>1$. Assume the wall separation of~\autoref{lem:rolling-wall-separation} and the pointwise bounds of~\autoref{prop:zpi-rolling} at each time $u\in[t_{2q},t]$, with $0<R\leq R_\infty(u)$ and $K+2\leq\Kmax(u)$. Write $\delta$ for the difference from the locally frozen solution with matching entrance data, also for the linearization. With frame and coframe entries taken in the fixed frame and its dual, one has
\be
\aligned
 \Big\|\Big(\delta\vS,\delta\vT,\frac{\delta\va}{t-t_{2q}},\delta\vb,\delta\ve,\delta\ve^*\Big)(t)\Big\|_{G^\infty_{s,R|K}}
 &\lesssim_{n,s}\int_{t_{2q}}^t \Phi_{2|K}^{\mathrm{Kas}}(u)\,du,\\
 \Big\|\Big(\delta\vS',\delta\vT',\frac{\delta\va'}{t-t_{2q}},\delta\vb',\delta\ve',\delta(\ve^*)'\Big)(t)\Big\|_{G^\infty_{s,R|K}}
 &\lesssim_{n,s}\int_{t_{2q}}^t \Phi_{2|K}^{\mathrm{Kas}}(u)\,V_K(u)\,du,
\endaligned
\ee
The constants also depend on the fixed bound for the frame and its inverse. At $t=t_{2q}$ the quotients extend by zero.
\end{proposition}

\begin{proof}
Every term discarded in the Kasner evolution equations~\eqref{Kasner-epoch-evol} contains a bracket bounded by $e^{-\hsub/2}$, and the other brackets are bounded by one. The coefficient estimate of~\autoref{prop:zpi-rolling} gives the bound $C_{n,s}\Phi_{2|K}^{\mathrm{Kas}}$ for the nonlinear sources. For a linearized term of differential order at most two, let $q$ count the derivatives on its linearized factor. The reference factors have total order at most $2-q$. The derivative estimate of~\autoref{lem:zpi-bound} costs at most a fixed multiple of $((K+2)^s/R)^q$ on the linearized factor. Thus at most two powers of the maximum in $\Phi_{2|K}^{\mathrm{Kas}}$ are needed in all, using the exponential estimate of~\autoref{lem:expo-Gev} alone for a coefficient of order zero. Since $q\leq2$ for $\va',\xi'$ and $q\leq1$ for $\vS',\vT',\vb'$, the pointwise product inequality gives $C_{n,s}\Phi_{2|K}^{\mathrm{Kas}}V_K$. For the frame and coframe we use $\ve'_j=\sum_i\xi'^i_j\ve_i$ and differentiate the duality relation $\ve^{*i}(\ve_j)=\delta^i_j$ in time and in the linearization parameter. Every term in the resulting evolution equations still contains a discarded bracket.

The fixed spatial derivatives commute with $\del_t$, and every fixed spatial point of $\Mcal_t$ belongs to all earlier slices back to $t_{2q}$. We integrate the source bounds and use the triangle inequality in the truncated norm. Finally, $\del_t\delta\va=\delta\vb$ and $\del_t\delta\va'=\delta\vb'$ give a second integral with kernel $t-u\leq t-t_{2q}$, proving both estimates.
\end{proof}

\subsection{Localized exponents and velocities during a bounce}
\label{subsec:linearized-local-trajectories}

\paragraph{The frozen trajectory and its variations.}
At the entrance $t_i=t_{2q+1}$ we freeze $C_A^0=C_A(t_i,x)\ne0$ at each spatial point. The projector onto wall $A$ and the reflection in this wall are given by
\be
P_A V=V-\frac12(w_A\cdot V)w_A,\qquad R_A V=V-(w_A\cdot V)w_A .
\ee
We evaluate the parameters $\mu_\diamond,t_\diamond$ of the frozen profile~\eqref{va-vb-single-wall}--\eqref{mu-tau-params} at $t_i$ with coefficient $C_A^0$. The turning time $t_\diamond$ of this profile may differ from that of the Einstein solution. With $X=\mu_\diamond(t-t_\diamond)$ we obtain
\be
\aligned
 \va_{\rm fro}(t)&=P_A\big(\va(t_i)+(t-t_i)\vb(t_i)\big)
 +\frac12\Big(\log\frac{2|C_A^0|}{\mu_\diamond}+\log\cosh X\Big)w_A,\\
 \vb_{\rm fro}(t)&=P_A\vb(t_i)+\frac12\mu_\diamond\tanh X\,w_A .
\endaligned
\ee
All parameters depend on $x$. We differentiate at fixed $t_i$ and $t$.
For $z=w_A\cdot\va$ and $U_A=C_A^2e^{-2z}$, a fixed-time derivative satisfies $DU_A=2C_Ae^{-2z}DC_A-2U_A Dz$. For $C_A\ne0$ this is $-2U_A D(z-\log|C_A|)$. Thus the change of the coefficient shifts the effective wall. The first formula still holds at a zero. For the frozen profile we have
\bse
\bel{eq:turn-differentiation}
 D(w_A\cdot\vb_{\rm fro})=\tanh X\,D\mu_\diamond+
 \frac{\mu_\diamond}{\cosh^2 X}(X D\log\mu_\diamond-\mu_\diamond D t_\diamond).
\ee
At the turn the right-hand side is $-\mu_\diamond^2 D t_\diamond$. For any observed time $u\geq t_i$ we also obtain
\be
 \int_{t_i}^u4(C_A^0)^2e^{-2w_A\cdot\va_{\rm fro}(t)}\,dt
 =\mu_\diamond\bigl(\tanh X(u)-\tanh X(t_i)\bigr)\leq2\mu_\diamond.
\ee
\ese
The full change $2\mu_\diamond$ is the limit as the two phases tend to $-\infty$ and $+\infty$. Neither estimate divides by the instantaneous normal velocity.

Along a twice differentiable family of entrance data, a prime denotes the first variation and a double prime the second. For $f=\mu_\diamond$ or $C_A^0$ we obtain
\be
 (\log|f|)'=\frac{f'}f,\qquad
 (\log|f|)''=\frac{f''}f-\Big(\frac{f'}f\Big)^2,\qquad
 X'=X\frac{\mu_\diamond'}{\mu_\diamond}-\mu_\diamond t_\diamond'.
\ee
Differentiating $X=\mu_\diamond(t-t_\diamond)$ directly gives
\be
 X''=X\frac{\mu_\diamond''}{\mu_\diamond}-2\mu_\diamond't_\diamond'-\mu_\diamond t_\diamond''.
\ee
The first variations are given in~\autoref{prop:single-wall-linear-profile} below. For the second variations we find
\be
\aligned
 w_A\cdot\va_{\rm fro}''&=\frac{C_A^{0\prime\prime}}{C_A^0}
 -\Big(\frac{C_A^{0\prime}}{C_A^0}\Big)^2
 -\frac{\mu_\diamond''}{\mu_\diamond}+\Big(\frac{\mu_\diamond'}{\mu_\diamond}\Big)^2
 +\tanh X\,X''+\cosh^{-2}X\,(X')^2,\\
 w_A\cdot\vb_{\rm fro}''&=\mu_\diamond''\tanh X+
 \cosh^{-2}X\Big(2\mu_\diamond'X'+\mu_\diamond X''-2\mu_\diamond\tanh X\,(X')^2\Big).
\endaligned
\ee
For spatial differentiation we keep the order of the fixed frame derivatives. For a nonempty ordered multi-index $I$ we sum over partitions $\pi$ of its positions into nonempty blocks $B$, writing $I_B$ for the subsequence of indices in the positions of $B$. Thus
\be
\aligned
 \ehat_I\log|f|&=\sum_\pi(-1)^{|\pi|-1}(|\pi|-1)!\prod_{B\in\pi}\frac{\ehat_{I_B} f}{f},\\
 \ehat_I H(X)&=\sum_\pi H^{(|\pi|)}(X)\prod_{B\in\pi}\ehat_{I_B}X,
 \qquad H=\log\cosh\ \text{or}\ \tanh .
\endaligned
\ee
Indeed, the next derivative either creates a singleton block by differentiating the outer function or enters one existing block. This proves the formulas by induction without commuting frame fields. The product rule applies to $X$ and $\mu_\diamond\tanh X$. Adding one derivative in the family parameter gives the corresponding formulas for the linearization, since the differentiation frame is fixed. In particular, at each order $K$, summation with the pointwise weights of~\autoref{subsec:truncated-pointwise-gevrey} yields
\be
 \|\log|f|\|_{\dot{G}^\infty_{s,R|K}}\leq\sum_{j=1}^K\frac{1}{j(j!)^{s-1}}\,\bigl(\|1/f\|_\infty \|f\|_{\dot{G}^\infty_{s,R|K}}\bigr)^j,\qquad
 \|(\log|f|)'\|_K\leq\|1/f\|_K\|f'\|_K .
\ee
For $H$ above, $|H^{(j)}|\leq 2^j j!$ for $j\geq1$. Indeed the polynomials for consecutive derivatives of $\tanh$ satisfy $P_0(y)=y$ and $P_{j+1}=(1-y^2)P_j'$, so their coefficient sums in absolute value grow by at most $2(j+1)$ at step $j$. Since $(\log\cosh)'=\tanh$, the same argument applies to both functions. Grouping the partitions by block sizes as in~\autoref{subsec:Gevrey-calculus}, we obtain
\be
 \|H(X)\|_{\dot{G}^\infty_{s,R|K}}\leq\sum_{j=1}^K
 \frac{1}{(j!)^{s-1}}\,\bigl(2\|X\|_{\dot{G}^\infty_{s,R|K}}\bigr)^j,\qquad
 \|(H(X))'\|_K\leq\|H'(X)\|_K\|X'\|_K.
\ee
For the logarithm the extra factor $1/j$ above comes from $(j-1)!/j!$. These estimates preserve the radius and display separately the cost of the inverse normal speed.

\paragraph{Relative derivatives of the incoming normal speed.}
For any scalar $f$ with $|f|\geq m>0$, the analytic composition estimate of~\autoref{subsec:Gevrey-calculus} gives
\bel{eq:single-wall-inverse}
 \|1/f\|_K\leq\frac1m\sum_{j=0}^K
 \frac{1}{(j!)^{s-1}}\,\bigl(\|f\|_{\dot{G}^\infty_{s,R|K}}/m\bigr)^j,\qquad
 \|(1/f)'\|_K\leq\|1/f\|_K^2\|f'\|_K.
\ee
Indeed, the absolute value of the $j$th derivative of the inverse is at most $j!m^{-j-1}$ on the range of $f$. This distinction between a pointwise lower bound and control of the inverse in the truncated norm will matter at the endpoints.

We denote the beginning of the preceding Kasner epoch by $t_b=t_{2q}$. The relative normal velocity conditions~\eqref{eq:incoming-log-speed} and~\eqref{eq:incoming-linear-speed} are imposed at $t_b$, whereas $\mu_\diamond$ is determined at $t_i$. When $|w_A\cdot\vb(t_b)|$ is small, a small absolute change in velocity may cause a large relative error. We first estimate the change relative to the initial normal velocity and then isolate the contribution of the wall potential at entry. In the next lemma a prime denotes either $\ehat_l$ or a unit variation of the data, with the wall and times fixed.

\Needspace{4\baselineskip}
\begin{lemma}[Relative derivatives of the frozen normal speed]\label{lem:incoming-log-speed}
Assume~\eqref{eq:incoming-log-speed} or~\eqref{eq:incoming-linear-speed}, respectively, through order $K$ at radius $R_b=R_\infty(t_b)$. On the entrance ball take $0<R\leq R_b$. When the norm subtracted in the denominator is strictly less than one, one has
\bel{eq:relative-kasner-end}
 \Big\|\frac{w_A\cdot\vb'(t_i)}{w_A\cdot\vb(t_i)}\Big\|_K
 \leq
 \frac{C_{\rm in}/R_b+\Big\|\frac{w_A\cdot(\vb'(t_i)-\vb'(t_b))}{w_A\cdot\vb(t_b)}\Big\|_K}
 {1-\Big\|\frac{w_A\cdot(\vb(t_i)-\vb(t_b))}{w_A\cdot\vb(t_b)}\Big\|_K}.
\ee
With $\chi=4(C_A^0)^2 W_A(t_i)/(w_A\cdot\vb(t_i))^2$, one has
\bel{eq:relative-frozen-speed}
 \frac{\mu_\diamond'}{\mu_\diamond}
 =\frac{w_A\cdot\vb'(t_i)}{w_A\cdot\vb(t_i)}
 +\frac{\chi}{1+\chi}\Big(\frac{C_A^{0\prime}}{C_A^0}-w_A\cdot\va'(t_i)
 -\frac{w_A\cdot\vb'(t_i)}{w_A\cdot\vb(t_i)}\Big).
\ee
In particular, for $\|\chi\|_K<1$ one obtains
\be
 \Big\|\frac{\mu_\diamond'}{\mu_\diamond}\Big\|_K
 \leq\frac{\Big\|\frac{w_A\cdot\vb'(t_i)}{w_A\cdot\vb(t_i)}\Big\|_K+
 \|\chi\|_K\big(\|C_A^{0\prime}/C_A^0\|_K+\|w_A\cdot\va'(t_i)\|_K\big)}{1-\|\chi\|_K}.
\ee
\end{lemma}
The incoming normal speed and the active coefficient can be small for different reasons. We estimate their inverses separately.

\begin{proof}
We write $w_A\cdot\vb(t_i)=w_A\cdot\vb(t_b)+w_A\cdot(\vb(t_i)-\vb(t_b))$. We divide this identity and its variation separately by $w_A\cdot\vb(t_b)$, then invert the first quotient by a geometric series in the truncated algebra. Restriction to the later ball and reduction of the radius do not increase the norm. Differentiating $\log\mu_\diamond=\log|w_A\cdot\vb(t_i)|+\frac12\log(1+\chi)$ gives~\eqref{eq:relative-frozen-speed}. We combine the two terms involving $w_A\cdot\vb'(t_i)$ before expanding $(1+\chi)^{-1}$.
\end{proof}

By the spatial condition~\eqref{eq:incoming-log-speed} through order $K$, we have
\bel{eq:incoming-Ds}
 \aligned
 \big\|\log|w_A\cdot\vb(t_b)|\big\|_{\dot{G}^\infty_{s,R_b|K+1}}
 &\leq\sqrt n\,D_s,\qquad D_s=C_{\rm in}\sum_{j\geq1}j^{-s},\\
 \Big\|\frac1{w_A\cdot\vb(t_b)}\Big\|_{G^\infty_{s,R_b|K+1}}
 &\leq e^{\sqrt n D_s}\Big\|\frac1{w_A\cdot\vb(t_b)}\Big\|_\infty .
 \endaligned
\ee
Indeed, we split each ordered multi-index of length $j$ at its last index. The weight is $R_b/j^s$ times the preceding weight. The square sum over the last indices costs at most $\sqrt n\,C_{\rm in}/R_b$. We sum in $j$ and apply the relative exponential estimate~\eqref{eq:relative-gevrey-exponential-summed}. Hence~\autoref{prop:linear-far-wall} bounds the two relative increments in~\eqref{eq:relative-kasner-end} by a constant times
\be
 e^{\sqrt n D_s}\Big\|\frac1{w_A\cdot\vb(t_b)}\Big\|_\infty
 \int_{t_b}^{t_i}\Phi_{2|K}^{\mathrm{Kas}}(v)\big(1+V_K(v)\big)\,dv
\ee
for a data variation, with $R\leq\inf_{[t_b,t_i]}R_\infty$ and $K+2\leq\inf_{[t_b,t_i]}\Kmax$. For $\prime=\ehat_l$ we use $\Phi_{2|K+1}^{\mathrm{Kas}}$ and replace $1+V_K$ by $1+(K+1)^s/R$, requiring $K+3\leq\inf\Kmax$. Finally we have
\be
 \|\chi\|_K\leq4\|C_A^0\|_K^2\Big\|\frac1{w_A\cdot\vb(t_i)}\Big\|_K^2
 \exp\Big(-2\inf(w_A\cdot\va(t_i))+s\big(2\|w_A\cdot\va(t_i)\|_{\dot{G}^\infty_{s,R|K}}\big)^{1/s}\Big).
\ee
Under the hypothesis of~\eqref{eq:relative-kasner-end}, the same geometric series gives
\be
 \Big\|\frac1{w_A\cdot\vb(t_i)}\Big\|_K\leq
 \frac{\big\|1/(w_A\cdot\vb(t_b))\big\|_K}
 {1-\big\|w_A\cdot(\vb(t_i)-\vb(t_b))/(w_A\cdot\vb(t_b))\big\|_K}.
\ee
The relative bound at $t_b$ alone supplies no absolute lower bound for $|w_A\cdot\vb(t_b)|$ uniform in $q$.

\paragraph{Velocity bounds up to the observation time.}
We work on any interval starting at $t_i$, including a partial bounce. We assume $\inf|w_A\cdot\vb(t_b)|>0$ on the ball under consideration. For complete passages satisfying the smallness conditions for the normal dynamics~\eqref{eq:normal-passage-test}, \autoref{prop:linear-depth} below gives a lower bound for $|w_A\cdot\vb(t_i)|$. By~\eqref{eq:incoming-Ds} we have
\be
\aligned
 &\Big\|\frac{w_A\cdot(\vb(t_i)-\vb(t_b))}{w_A\cdot\vb(t_b)}\Big\|_K
 +R\Big\|\frac{w_A\cdot(\vb'(t_i)-\vb'(t_b))}{w_A\cdot\vb(t_b)}\Big\|_K\\
 &\leq e^{\sqrt n D_s}\Big\|\frac1{w_A\cdot\vb(t_b)}\Big\|_\infty
 \big(\|w_A\cdot(\vb(t_i)-\vb(t_b))\|_K+R\|w_A\cdot(\vb'(t_i)-\vb'(t_b))\|_K\big).
\endaligned
\ee
If the right-hand side is at most $1/4$, then~\eqref{eq:relative-kasner-end} gives $\|(w_A\cdot\vb'(t_i))/(w_A\cdot\vb(t_i))\|_K\leq5C_{\rm in}/(3R)$. If also
\be
 \|\chi\|_K\Big(1+R\Big\|\frac{C_A^{0\prime}}{C_A^0}\Big\|_K+R\|w_A\cdot\va'(t_i)\|_K\Big)\leq\frac14,
\ee
then~\autoref{lem:incoming-log-speed} yields, from the relative normal velocity condition~\eqref{eq:incoming-log-speed} or its linearized counterpart~\eqref{eq:incoming-linear-speed}, respectively, the \niceword{relative bound on the frozen speed}
\bel{eq:mu-relative-bound}
 \Big\|\frac{\mu_\diamond'}{\mu_\diamond}\Big\|_{G^\infty_{s,R|K}}\leq\frac{3C_{\rm in}}R .
\ee
Both tests hold on sufficiently late passages if $\|1/(w_A\cdot\vb(t_b))\|_\infty$, the duration of the Kasner epoch, $R^{-1}$ and the remaining amplitudes in the two tests and the source bounds are polynomial in $2+t_b$, while $\inf(w_A\cdot\va(t_i))$ and $\inf_{[t_b,t_i]}\hsub$ grow at least as a positive power of $2+t_b$ and
\be
 C_{n,s}\big((R/R_\infty)\Xi_{\va}\big)^{1/s}\leq\hsub/4
 \quad\text{on }[t_b,t_i],\qquad
 s(2\|w_A\cdot\va(t_i)\|_{\dot{G}^\infty_{s,R|K}})^{1/s}\leq\inf w_A\cdot\va(t_i) .
\ee
Indeed, the first inequality gives exponential decay of the Kasner source. The resulting inverse bound for $w_A\cdot\vb(t_i)$ is polynomial, so the second inequality gives exponential decay of $\|\chi\|_K$. Here the order requirements of the preceding paragraph apply. For complete passages,~\autoref{prop:linear-depth} below gives the required lower bound on $|w_A\cdot\vb(t_b)|$ once the Kasner error is controlled. For an unfinished passage we use the alternative at the end of~\autoref{sec:pointwise-estimates}, which depends only on the elapsed time. For the choice of radii, see~\autoref{prop:velocity-input} below and~\autoref{subsec:propagation-upper}.

To use~\eqref{eq:mu-relative-bound} inside the bounce, we anchor the phase at the entrance. Differentiating $X(t)=X(t_i)+(t-t_i)\mu_\diamond$ gives
\bel{eq:frozen-phase-variation}
 X'(t)=\frac{w_A\cdot\vb(t_i)}{\mu_\diamond}
 \Big(\frac{w_A\cdot\vb'(t_i)}{w_A\cdot\vb(t_i)}+w_A\cdot\va'(t_i)-\frac{C_A^{0\prime}}{C_A^0}\Big)
 +(t-t_i)\mu_\diamond\frac{\mu_\diamond'}{\mu_\diamond}.
\ee
Thus we need no separate estimate of $t_\diamond'$. Under the two tests above, $(w_A\cdot\vb(t_i))/\mu_\diamond=\operatorname{sgn}(w_A\cdot\vb(t_i))(1+\chi)^{-1/2}$ has norm at most $2$ by the binomial series. At any time $t$ during the bounce, differentiation of the frozen velocity gives
\bel{eq:frozen-phase-estimate}
\aligned
 \|\vb_{\rm fro}'(t)-P_A\vb'(t_i)\|_K
 &\leq C_n\|\mu_\diamond\|_K
 \Big(\frac{3C_{\rm in}}R\|\tanh X\|_K+\|\cosh^{-2}X\|_K\|X'(t)\|_K\Big),\\
 \|X'(t)\|_K
 &\leq 2\Big(\frac{5C_{\rm in}}{3R}+\|w_A\cdot\va'(t_i)\|_K+\Big\|\frac{C_A^{0\prime}}{C_A^0}\Big\|_K\Big)
 +\frac{3C_{\rm in}(t-t_i)}R\|\mu_\diamond\|_K .
\endaligned
\ee
The composition estimates above apply to $\tanh X$ and to $\cosh^{-2}X=1-\tanh^2 X$. For spatial derivatives, bounding each $\ehat_l\vb_{\rm fro}$ through $K$ bounds the sum for $\vb_{\rm fro}$ over orders $1$ through $K+1$ by $R\sqrt n\max_l\|\ehat_l\vb_{\rm fro}\|_K$, by splitting off the last index. The duration factor multiplies the derivative of the profile, which decays pointwise away from the turn.

\paragraph{Affine asymptotes and localized variables.}
We denote the incoming and outgoing affine asymptotes of the frozen profile by superscripts $-$ and $+$, respectively. Their normal positions are
\be
w_A\cdot\va_{\rm fro}^{\pm}(t)= \log(|C_A^0|/\mu_\diamond)\pm\mu_\diamond(t- t_\diamond).
\ee
The tangential parts agree. Since $w_A\cdot(\va_{\rm fro}-\va_{\rm fro}^{\pm})=\log(1+e^{-2|X|})$ for $\pm X\geq0$, the unprimed position error is at most $e^{-2|X|}$ there. Thus the corresponding affine trajectories, extrapolated to the same fixed time, satisfy
\be
\begin{aligned}
\va_{\rm fro}^+&=R_A\va_{\rm fro}^-+ \log(|C_A^0|/\mu_\diamond)w_A,\qquad
\vb_{\rm fro}^+=R_A\vb_{\rm fro}^-,\\
\va_{\rm fro}'{}^+&=R_A\va_{\rm fro}'{}^-+
\Bigl(\frac{C_A^{0\prime}}{C_A^0}- \frac{\mu_\diamond'}{\mu_\diamond} \Bigr)w_A,\qquad
\vb_{\rm fro}'{}^+=R_A\vb_{\rm fro}'{}^-.
\end{aligned}
\ee
The additional term in the linearized position accounts for the displacement of the reflecting hyperplane. On the branch $\pm X>0$, differentiating the logarithmic error gives
\be
 \big|w_A\cdot(\va_{\rm fro}'-(\va_{\rm fro}^{\pm})')\big|
 =\frac{2|X'|}{1+e^{2|X|}}\leq 2e^{-2|X|}|X'|.
\ee
We estimate $X'$ directly by~\eqref{eq:frozen-phase-variation}--\eqref{eq:frozen-phase-estimate}. Together with the velocity tail bound and~\autoref{lem:linear-bounce-kernel} below, this controls both matching errors at the fixed times.

For the Einstein solution, $X$ denotes the phase determined by the current $\va,\vb,C_A$ in~\autoref{def:local-trajectories}. It agrees with the frozen phase $\mu_\diamond(t-t_\diamond)$ at entry but may differ from it thereafter. The current position and velocity determine the affine branches $(\va^\pm,\vb^\pm)$. At a gravitational wall we correct only the shear as in~\autoref{def:local-gravity}, while at a symmetry wall we correct the frame, shear and torsion as in~\autoref{def:local-symmetry}. We call the corrected components $f^{\loc}$ the \niceword{localized variables} and recover $f$ before passing to the next interval. With $\mu$ and $\widetilde\vb_A$ as in~\autoref{def:local-trajectories} and~\autoref{lem:local-wall-primitive}, we have $\mu>0$ since $C_A\ne0$. At fixed time we obtain
\be
\aligned
 \widetilde\vb_A'&=\frac{w_A\cdot\vb'}{2C_A}-\frac{\widetilde\vb_A C_A'}{C_A},\\
 \mu'&=\frac{(w_A\cdot\vb)(w_A\cdot\vb')+4C_A^2W_A(C_A'/C_A-w_A\cdot\va')}{\mu},\\
 X'&=\frac{w_A\cdot\vb'+(w_A\cdot\vb)(w_A\cdot\va'-C_A'/C_A)}{\mu},\\
 (\va^\pm)'&=P_A\va'+ \frac12(\pm X'+C_A'/C_A-\mu'/\mu)w_A,\\
 (\vb^\pm)'&=P_A\vb'\pm\frac12 \mu'w_A.
\endaligned
\ee
At each fixed time we thus obtain the linearized reflection identities
\be
(\vb^+)'=R_A(\vb^-)',\qquad (\va^+)'=R_A(\va^-)'+(C_A'/C_A-\mu'/\mu)w_A.
\ee
The second identity accounts for the displacement of the effective reflecting hyperplane. Both identities hold at fixed time, before matching at the endpoints.

\paragraph{Evolution of the two branches.}
We write $\mathfrak r=w_A\cdot\del_t\vb-4C_A^2W_A$ for the scalar normal remainder. Thus $\mathfrak r'=w_A\cdot f_b$, where $f_b$ is the variation of the signed vector remainder. We distinguish the components whose evolution equations contain no contribution from the active wall. These components and their variations are constant in the single-wall system. In the full equations the discarded terms control their increments. In particular, by the evolution equations for $C_A$ in~\autoref{prop:linear-gravity-protected} and~\autoref{prop:linear-symmetry-protected} below, the same source bounds apply to $\del_t C_A$ as to $\mathfrak r$. To keep the dependence on small denominators explicit, we define the \niceword{active-wall coefficient bound}
\bel{eq:single-wall-coefficients}
 \mathcal C_{A,K,\eta}=1+\|(w_A\cdot\vb,C_A,1/C_A,\mu,(w_A\cdot\vb)/\mu)\|_{K,\eta}.
\ee
 For a collection we take the maximum over its components separately for the constant and linear terms in $\eta$. The identities in the preceding paragraph and~\eqref{eq:single-wall-inverse} give all the factors in this expression.

For the discarded terms on a bounce we use the spatial supremum $M$ of the dominant brackets in~\eqref{eq:dominant-bracket-supremum}. We fix $C_n$ and $C_{n,s}$ sufficiently large, with the same constants as in~\eqref{eq:local-kasner-sources}. For $j=1,2$, we set
\bel{eq:local-bounce-sources}
\aligned
 \Phi_j^{\mathrm{bou}}&= C_n\Phi_{j,0}\big(e^{-5\hsub/2}+(1+M)^2e^{-4\hsub}\big),\\
 \Phi_{j|K}^{\mathrm{bou}}&=\Phi_{j|K}^{\mathrm{Kas}}\big(e^{-2\hsub}+(1+M)^2e^{-7\hsub/2}\big).
\endaligned
\ee
For nonnegative wall heights, $M\leq1$ gives $\Phi_2^{\mathrm{bou}}\leq5C_n e^{-2\hsub-4\hstop}\Phi_2$ and $\Phi_{j|K}^{\mathrm{bou}}\leq5e^{-2\hsub}\Phi_{j|K}^{\mathrm{Kas}}$. For the truncated bounds we use~\autoref{prop:zpi-rolling} with $0<R\leq R_\infty$ and $K+j\leq\Kmax$. The size $\mathcal C_{A,K,\eta}$ of the active coefficients is not an error function and is kept separate.
\par\medskip
\noindent\begin{minipage}{\linewidth}
\small
\setlength{\tabcolsep}{3pt}
\renewcommand{\arraystretch}{1.16}
\centering
\textbf{Notation and bounds for the local estimates}\par\smallskip
\begin{tabular*}{\linewidth}{@{\extracolsep{\fill}}lll@{}}
\toprule
Quantity & Definition & Reference\\
\midrule
\multicolumn{3}{@{}l}{\emph{Error functions}}\\
$\Phi_{1,0}$ & $\Xi_{\ve}(\Xi_{\va}+\Xi_{\ve})/R_\infty+\Xi_{\vS}$ & \eqref{equa-Phione}\\
$\Phi_{2,0}$ & $2^s\Phi_{1,0}^2$ & \eqref{equa-Phitwo}\\
$\Phi_j$ & $\Phi_{j,0}e^{j(2\hstop-\hsub/4)},\ j=1,2$ & \eqref{equa-Phione}--\eqref{equa-Phitwo}\\
\midrule
\multicolumn{3}{@{}l}{\emph{Local error functions, $j=1,2$}}\\
$\Phi_j^{\mathrm{Kas}}$ & $C_n\Phi_{j,0}e^{-\hsub/2}$ & \eqref{eq:local-kasner-sources}\\
$\Phi_j^{\mathrm{bou}}$ & $C_n\Phi_{j,0}\big(e^{-5\hsub/2}+(1+M)^2e^{-4\hsub}\big)$ & \eqref{eq:local-bounce-sources}\\
$\Phi_{j|K}^{\mathrm{Kas}}$ &
$\begin{gathered}
\exp\!\big(-\hsub/2+C_{n,s}((R/R_\infty)\Xi_{\va})^{1/s}\big)\\[-1pt]
{}\cdot\max\!\big(\Xi_{\vS},\Xi_{\va},\Xi_{\va}(K+j)^s/R\big)^j
\end{gathered}$ & \eqref{eq:local-kasner-sources}\\
$\Phi_{j|K}^{\mathrm{bou}}$ & $\Phi_{j|K}^{\mathrm{Kas}}\big(e^{-2\hsub}+(1+M)^2e^{-7\hsub/2}\big)$ & \eqref{eq:local-bounce-sources}\\
\midrule
\multicolumn{3}{@{}l}{\emph{Norms and variations}}\\
$\|f\|_K$ & $\|f\|_{G^\infty_{s,R|K}}$ & \eqref{eq:local-pair-norm}\\
$\|f\|_{K,\eta}$ & $\|f\|_K+\eta\|f'\|_K$, $\eta\geq0$ & \eqref{eq:local-pair-norm}\\
$\mathcal V_j$ & $\max_{\ord(\nu)\leq j}\|\nu\|_{L^\infty(\Mcal_t)},\ j=1,2$ & \eqref{eq:local-pair-norm}\\
$V_K$ & $\|(\va',\xi')\|_{K+2}+\|(\vS',\vT',\vb')\|_{K+1}$ & \eqref{eq:local-pair-norm}\\
\midrule
\multicolumn{3}{@{}l}{\emph{Auxiliary quantities}}\\
$M$ & $\sup_{x\in\Mcal_t}\max_A W_A(t,x)$ & \eqref{eq:dominant-bracket-supremum}\\
$\mu$ & $\big((w_A\cdot\vb)^2+4C_A^2W_A\big)^{1/2}$ & \eqref{eq:local-normal-speed-amplitude}\\
$\mathcal C_{A,K,\eta}$ & $1+\|(w_A\cdot\vb,C_A,1/C_A,\mu,(w_A\cdot\vb)/\mu)\|_{K,\eta}$ & \eqref{eq:single-wall-coefficients}\\
\bottomrule
\end{tabular*}
\par\medskip
\textbf{Bounds for the discarded terms}\par\smallskip
\begin{tabular*}{\linewidth}{@{\extracolsep{\fill}}llll@{}}
\toprule
Regime & Norm & Nonlinear sources & Linearized sources\\
\midrule
Kasner epoch & Pointwise & $\Phi_2^{\mathrm{Kas}}$ & $\Phi_2^{\mathrm{Kas}}\mathcal V_2$\\
Bounce & Pointwise & $\Phi_2^{\mathrm{bou}}$ & $\Phi_2^{\mathrm{bou}}\mathcal V_2$\\
Kasner epoch & Truncated Gevrey & $\Phi_{2|K}^{\mathrm{Kas}}$ & $\Phi_{2|K}^{\mathrm{Kas}}V_K$\\
Bounce & Truncated Gevrey & $\Phi_{2|K}^{\mathrm{bou}}$ & $\Phi_{2|K}^{\mathrm{bou}}V_K$\\
\bottomrule
\end{tabular*}
\par\smallskip
\raggedright
We use the hypotheses of~\autoref{lem:linearized-wall-remainder} below. The truncated bounds hold up to constants depending on $n$, $s$ and the frame bound for $0<R\leq R_\infty$ and $K+2\leq\Kmax$. For the frame equation we use $j=1$, $\mathcal V_1$ and the corresponding first-order truncation with $K+1\leq\Kmax$.
\end{minipage}
\par\medskip

\begin{proposition}[Variation of the localized position and velocity during a bounce]\label{prop:linear-local-trajectories}
Assume the rolling bounds at order two, the wall separation of~\autoref{lem:rolling-wall-separation} and the reference bounds of~\autoref{prop:zpi-rolling} through $K+2\leq\Kmax$. On a bounce against wall $A$, one has
\be
\aligned
 & \|\del_t\widetilde\vb_A-2C_A W_A\|_{K,\eta}
 +\|\del_t\mu\|_{K,\eta}+\|\del_t\vb^\pm\|_{K,\eta}
 \lesssim_{n,s} \mathcal C_{A,K,\eta}^3 \Phi_{2|K}^{\mathrm{bou}}(1+\eta V_K),\\
 & \|\del_t\va^\pm-\vb^\pm\|_{K,\eta}
 \lesssim_{n,s}(1+\|1/\mu\|_{K,\eta}) \mathcal C_{A,K,\eta}^3 \Phi_{2|K}^{\mathrm{bou}}(1+\eta V_K).
\endaligned
\ee
The constant and linear terms in $\eta$ give the respective bounds for the solution and its linearization. Integrating between any two times bounds the increment of each velocity. For the exponents we add the integral of the velocity defect with kernel $\overline t-t$ to the integral of the last defect. For the exact single-wall flow all these defects vanish.
\end{proposition}

\begin{proof}
From the normal equation and the definition of the localized trajectories, we obtain
\bse
\be
\aligned
 d_A&=\frac{\mathfrak r}{2C_A}-\widetilde\vb_A\,\del_t\log|C_A|,\\
 \del_t\mu&=\frac{w_A\cdot\vb}{\mu}\,\mathfrak r+\Big(\mu-\frac{(w_A\cdot\vb)^2}{\mu}\Big)\del_t\log|C_A|,\\
 \del_t X-\mu&=\frac{\mathfrak r-(w_A\cdot\vb)\del_t\log|C_A|}{\mu},\\
 \del_t\vb^\pm&=P_A(\del_t\vb-2C_A^2W_Aw_A)\pm\frac12(\del_t\mu)w_A,\\
 \del_t\va^\pm-\vb^\pm&=\frac12\Big(\pm(\del_t X-\mu)+\del_t\log|C_A|-\frac{\del_t\mu}{\mu}\Big)w_A.
\endaligned
\ee
Here $d_A$ is the defect of~\autoref{lem:local-wall-primitive}. Each product in the first estimate contains one discarded source and at most three factors from $\mathcal C_{A,K,\eta}$, since $\widetilde\vb_A=(w_A\cdot\vb)/(2C_A)$. The last identity introduces at most one extra factor $\mu^{-1}$. Expanding the variation of each product proves the two estimates. At order zero the identities $|w_A\cdot\vb|\leq\mu$ and
\be
\aligned
 |\mu'|&\leq |w_A\cdot\vb'|+\mu\big(|C_A'/C_A|+|w_A\cdot\va'|\big),\\
 \Bigl|\Bigl(\frac{w_A\cdot\vb}{\mu}\Bigr)'\Bigr|
 &\leq 2|w_A\cdot\vb'|/\mu+|C_A'/C_A|+|w_A\cdot\va'|
\endaligned
\ee
\ese
show more precisely that the variations in the first line cost at most one inverse power of $\mu$, and those in the second at most two. The variation of $d_A$ itself involves no such power.
\end{proof}

\subsection{Localized shear at a gravitational wall}

\paragraph{Hierarchy of the linearized equations.}
Consider an interval $[t_{2q+1},t_{2q+2}]$ associated with the gravitational wall $A=1$. The frame and torsion equations have no contribution from this wall. Hence, denoting their sources by $f_{e,i}$ and $f_{T,ij}^k$, respectively, we have
\be
\del_t \ve'_i=f_{e,i},\qquad \del_t \vT'^k{}_{ij}=f_{T,ij}^k,\qquad \del_t C_1'= \frac12 f_{T,(n-1)n}^1 .
\ee
Varying the dominant shear equation and using the operators $\mathcal T_i{}^j$ and $\mathcal D_i{}^j$ of~\autoref{def:local-gravity}, we obtain
\be
 \del_t \vS'_i{}^j=- (2C_1W_1\mathcal T_i{}^j)'-(\mathcal D_i{}^j(2C_1W_1))'+f_{S,i}{}^j,\qquad i<j.
\ee
 By~\autoref{lem:linearized-wall-remainder} below, the discarded sources $f_{e,i}$, $f_{T,ij}^k$ and $f_{S,i}{}^j$ are bounded pointwise by $\Phi_2^{\mathrm{bou}}(t)\mathcal V_2(t)$, where $\Phi_2^{\mathrm{bou}}$ is the bounce bound~\eqref{eq:local-bounce-sources} and $\mathcal V_2$ measures the variations through differential order two in~\eqref{eq:local-pair-norm}. We retain the derivatives of the variations in the active term $(\mathcal D_i{}^j(2C_1W_1))'$.

\begin{lemma}[Slowly varying components during a gravitational bounce]\label{prop:linear-gravity-protected}
Under the truncated bounds stated above, on a gravitational bounce satisfying the hypotheses of~\autoref{lem:linearized-wall-remainder} below (bounds on the discarded terms), let $f$ be a component of $\vT$, $\ve$ or $\vS_i{}^j$ with the shear indices restricted to $i\ne1$, $j\notin\{n-1,n\}$. Throughout each subinterval $[\underline t,\overline t]$ one has
\be
 \sup_{\underline t\leq t\leq\overline t}\|f(t)-f(\underline t)\|_{K,\eta}
 \lesssim_{n,s}\int_{\underline t}^{\overline t} \Phi_{2|K}^{\mathrm{bou}}(s)(1+\eta V_K(s))\,ds.
\ee
For the same components, including $C_1$ by linearity, one has at $x\in\Mcal_t$ and $\underline t\leq t'\leq t\leq\overline t$
\be
 |f'(t,x)-f'(t',x)|\lesssim\int_{t'}^t \Phi_2^{\mathrm{bou}}(s)\mathcal V_2(s)\,ds .
\ee
\end{lemma}

\begin{proof}
The active contributions in the equations above vanish identically for the indicated components, including their variations. We integrate the remaining sources using~\autoref{lem:linearized-wall-remainder} below.
\end{proof}

\paragraph{Linearization of the localized shear.}
To eliminate the active bracket from the remaining shear equations, we differentiate the correction in~\autoref{def:local-gravity} and obtain
\be
 ((\vS_i{}^j)^{\loc})'= \vS'_i{}^j+ \widetilde\vb_1'\mathcal T_i{}^j+ \widetilde\vb_1(\mathcal T_i{}^j)'+(\mathcal D_i{}^j)'(\widetilde\vb_1)+ \mathcal D_i{}^j(\widetilde\vb_1'),\qquad i<j.
\ee

The term $(\mathcal D_i{}^j(d_1))'$ contains a spatial derivative of the discarded sources, as already seen in the nonlinear calculation of \autoref{sec:approximations}. We keep this term explicitly; the cancellation alone does not give a closed estimate at differential order $2$.

\begin{proposition}[Localized shear and its variation at a gravitational wall]\label{prop:linear-local-gravity}
Under the conditions of~\autoref{prop:linear-gravity-protected}, one has
\be
 \|\del_t(\vS_i{}^j)^{\loc}-\mathcal D_i{}^j(d_1)\|_{K,\eta}
 \lesssim_{n,s} \Phi_{2|K}^{\mathrm{bou}}(1+\eta V_K)\big(1+\mathcal C_{1,K,\eta}^3\|\vT\|_{K,\eta}+\|\widetilde\vb_1\|_{K,\eta}
 +\max_k\|\ehat_k\widetilde\vb_1\|_{K,\eta}\big).
\ee
If $K+3\leq\Kmax$ and the reference bounds hold through this order, the differentiated term satisfies
\be
 \|\mathcal D_i{}^j(d_1)\|_{K,\eta}\lesssim_{n,s}
 \|\ve\|_{K,\eta}\frac{(K+1)^s}{R}
 B_{K+1,\eta}^3 E_{K+1}(1+\eta V_{K+1}).
\ee
For the pointwise linearization one has
\be
 \big|\del_t((\vS_i{}^j)^{\loc})'-(\mathcal D_i{}^j(d_1))'\big|\lesssim \Phi_{2,0}^2 e^{c_n\hstop}\Phi_2^{\mathrm{bou}}\mathcal V_2.
\ee
In particular the variations of the localized shear are constant in time for the single-wall equations.
\end{proposition}

\begin{proof}
In the nonlinear identity of~\autoref{prop:local-gravity}, $\mathcal T_i{}^j$ is linear in the torsion components. The commutator with $\mathcal D_i{}^j$ differentiates only the frame coefficients in time. We therefore use the source bounds for $\del_t\vT$ and $\del_t\ve$, the estimate for $d_1$ in~\autoref{prop:linear-local-trajectories} and the product inequality. To estimate $\mathcal D_i{}^j(d_1)$ itself, we express each moving derivative in the fixed frame and apply~\autoref{prop:linear-local-trajectories} to $d_1$ at order $K+1$. The product rule includes the linearization of the frame coefficient and keeps the inactive exponential factor in $E_{K+1}$. The fixed derivative in the last term costs $(K+1)^s/R$ at order $K+1$ by~\autoref{lem:zpi-bound}. Applying the variation to the same identity gives the linear term in these bounds. The result is
\be
 \del_t((\vS_i{}^j)^{\loc})'=(\term^{\neq 1}_2)'+(d_1\mathcal T_i{}^j+ \widetilde\vb_1\del_t\mathcal T_i{}^j)' +(\mathcal D_i{}^j(d_1))'+([\del_t,\mathcal D_i{}^j](\widetilde\vb_1))'.
\ee
The source terms and $\del_t\vT'$ and $\del_t\ve'$ are controlled by \autoref{lem:linearized-wall-remainder} below; the bound on $d_1'$ follows from \autoref{prop:linear-local-trajectories}. All these terms, except for $(\mathcal D_i{}^j(d_1))'$, satisfy the desired estimate by the product rule and $|C_1|^{-1}\leq e^{\hstop}$. In the last commutator we use $[\del_t,\ve_k](\widetilde\vb_1)=(\del_t\ve_k)(\widetilde\vb_1)$ and the bound on the first frame derivatives of $\widetilde\vb_1$ and $\widetilde\vb_1'$, of differential orders at most $2$. For the single-wall equations every term on the right vanishes identically.
\end{proof}

\subsection{Localized frame, shear and torsion at a symmetry wall}

\paragraph{Hierarchy of the linearized equations.}
Consider now an interval associated with the symmetry wall $A=m$, $2 \leq m\leq n$. Set $J_m\coloneqq2C_mW_m= \vS_{m-1}{}^m W_m$, so that
\be
J_m'= 2W_m(C_m'-2C_m w_m\cdot\va').
\ee
The frame and shear equations for this active wall read
\bse
\be
\aligned
\del_t \ve'_i&= \delta_{im}(J_m\ve_{m-1})'+ f_{e,i},\\
\del_t \vS'_i{}^j&= \bigl(J_m(\delta_{im} \vS_{m-1}{}^j- \delta_{j(m-1)} \vS_i{}^m)\bigr)' + f_{S,i}{}^j,\qquad i<j.
\endaligned
\ee
The corresponding torsion equations are
\be
\begin{aligned}
\del_t \vT'^k{}_{ij}={} & \bigl(J_m(- \delta_{im} \vT^k{}_{j(m-1)}
+ \delta_{jm} \vT^k{}_{i(m-1)}- \delta_{k(m-1)} \vT^m{}_{ij})\bigr)'\\
& + \delta_{k(m-1)} \bigl((\delta_{jm} \ve_i- \delta_{im} \ve_j)(J_m)\bigr)' + f_{T,ij}^k .
\end{aligned}
\ee
\ese
 In particular, only the discarded terms enter the evolution of the wall coefficient $C_m$, so $\del_t C_m'=\tfrac12 f_{S,m-1}{}^m$.

\begin{lemma}[Slowly varying components during a symmetry bounce]\label{prop:linear-symmetry-protected}
Under the same hypotheses on a symmetry bounce against $A=m$, the truncated and pointwise increment bounds of~\autoref{prop:linear-gravity-protected} hold for the following components and their linearizations:
\bei
\item $C_m$ and the frame vectors $\ve_i$, $i\neq m$;
\item the shear components $\vS_i{}^j$ with $i\neq m$, $j\neq m-1$;
\item the torsion components $\vT^k{}_{ij}$ with $i,j\neq m$, $k\neq m-1$.
\eei
For $\underline t\le t\le\overline t$ the remaining frame vector satisfies
\be
 \Big\|\ve_m(t)-\ve_m(\underline t)-\int_{\underline t}^t J_m\ve_{m-1}\,ds\Big\|_{K,\eta}
 \lesssim_{n,s}\int_{\underline t}^t \Phi_{2|K}^{\mathrm{bou}}(1+\eta V_K)\,ds.
\ee
In particular, at a fixed spatial point and for $\underline t\leq t'\leq t\leq\overline t$, the linearization satisfies
\be
\begin{aligned}
\ve'_m(t,x) - \ve'_m(t',x)
={} & \int_{t'}^t \Bigl((J_m)'\ve_{m-1}+ J_m\ve'_{m-1} \Bigr)(s,x) \, ds
+ \Obig\Bigl(\int_{t'}^t \Phi_2^{\mathrm{bou}}(s)\mathcal V_2(s) \, ds\Bigr).
\end{aligned}
\ee
\end{lemma}

\begin{proof}
The restrictions on the indices make the corresponding active contributions vanish. For $\ve'_m$, the formula follows by integrating the frame equation in coordinate time. The term $\ve'_{m-1}$ in the displayed integral is one of the variations whose evolution was just estimated.
\end{proof}

\paragraph{Linearization of the localized frame, shear, and torsion.}
With $p=m-1$, we differentiate the formulas in~\autoref{def:local-symmetry} and obtain
\be
\aligned
 (\ve_i^{\loc})'&= \ve_i'-\delta_{im}(\widetilde\vb_m'\ve_p+ \widetilde\vb_m\ve_p'),\\
 ((\vS_i{}^j)^{\loc})'&= \vS'_i{}^j-\widetilde\vb_m'(\delta_{im} \vS_p{}^j-\delta_{jp} \vS_i{}^m)-\widetilde\vb_m(\delta_{im} \vS'_p{}^j-\delta_{jp} \vS'_i{}^m),\qquad i<j.
\endaligned
\ee
We determine the torsion variations by differentiating the commutator of the localized frame. We obtain
\be
 \sum_k\big(((\vT^k{}_{ij})^{\loc})'\ve_k^{\loc}+(\vT^k{}_{ij})^{\loc}(\ve_k^{\loc})'\big)
 =[(\ve_i^{\loc})',\ve_j^{\loc}]+[\ve_i^{\loc},(\ve_j^{\loc})'].
\ee
This is also the variation of the explicit formula in \autoref{lem:local-symmetry-torsion}; in particular, the term quadratic in $\widetilde\vb_m$ must be varied. As in \autoref{part:1}, the torsion evolution involves spatial derivatives of the frame errors. In \autoref{subsec:linearized-symmetry-impulses} we exploit triangularity to estimate the transfer of the relevant wall coefficients directly.

\begin{proposition}[Localized variables at a symmetry wall and their linearization]\label{prop:linear-local-symmetry}
Under the conditions of~\autoref{prop:linear-symmetry-protected}, one has
\be
 \|\del_t(\ve^{\loc},\vS^{\loc})\|_{K,\eta}
 \lesssim_{n,s} \Phi_{2|K}^{\mathrm{bou}}(1+\eta V_K)
 \Big(1+\|\widetilde\vb_m\|_{K,\eta}+\mathcal C_{m,K,\eta}^3\|(\ve,\vS)\|_{K,\eta}\Big).
\ee
For the pointwise linearization one has
\be
 \max_i|\del_t(\ve_i^{\loc})'|_{g_{\ehat}}+ \max_{i<j}|\del_t((\vS_i{}^j)^{\loc})'|\lesssim \Phi_{2,0}^2 e^{c_n\hstop}\Phi_2^{\mathrm{bou}}\mathcal V_2.
\ee
For the torsion, put $P_i=\ve_i^{\loc}$ and denote its dual by $P^{*i}$. One has
\be
 \|\del_t\vT^{\loc}\|_{K,\eta}
 \lesssim_n\|P^*\|_{K,\eta}
 \Big(\max_{i,j}\|[\del_t P_i,P_j]\|_{K,\eta}
 +\|\vT^{\loc}\|_{K,\eta}\|\del_t P\|_{K,\eta}\Big).
\ee
For $K+3\leq\Kmax$ and the corresponding reference bounds, the bracket in this estimate is bounded by
\be
 \|[\del_t P_i,P_j]\|_{K,\eta}\lesssim_n
 \Bigl(\frac{(K+1)^s}{R}
 +\max_{a,b}\|[\ehat_a,\ehat_b]\|_K\Bigr)
 \|\del_t P\|_{K+1,\eta}\|P\|_{K+1,\eta}.
\ee
For the single-wall equations the variations of the localized frame, shear and torsion are constant in time.
\end{proposition}

\begin{proof}
Varying the evolution equations in the proof of~\autoref{prop:local-symmetry}, we obtain for the localized frame
\be
 \del_t(\ve_i^{\loc})'=(R_{e,i})'-\delta_{im}(d_m'\ve_p+d_m\ve_p'+ \widetilde\vb_m' R_{e,p}+ \widetilde\vb_m(R_{e,p})').
\ee
The shear equation has the same structure since the equations for the shear components multiplied by $\widetilde\vb_m$ contain no contribution from wall $m$. The estimates follow from \autoref{lem:linearized-wall-remainder} below and \autoref{prop:linear-local-trajectories}. Pairing the time derivative of $[P_i,P_j]=\sum_k(\vT^k{}_{ij})^{\loc}P_k$ with $P^{*l}$ and using antisymmetry gives the torsion bound. Its linear term includes the variation of the dual frame as well as both variations of the bracket. Expanding the bracket in the fixed frame gives one derivative of either coefficient or a bracket of two fixed frame fields. The former terms cost $(K+1)^s/R$ by~\autoref{lem:zpi-bound}. Applying the frame estimate at order $K+1$ keeps the factor $E_{K+1}$, at the cost of the indicated extra order. If only the active wall is kept, the frame and shear equations have zero right-hand sides both before and after variation; the commutator identity then gives zero evolution for the torsion variations.
\end{proof}

\subsection{Comparison in the original variables throughout a bounce}
\label{subsec:single-wall-linearization}

\paragraph{Velocity, position and the original frame.}
We compare the solution and its linearization with the frozen motion, keeping the estimates uniform as the normal speed tends to zero on bounded time intervals.

\paragraph{The original evolution equations and their linearization.}

Varying the wall brackets and coefficients at a fixed spatial point and a fixed time, we obtain
\be
W_A' =-2W_A w_A\cdot\va',\qquad C_1' = \frac12 \vT'^1{}_{(n-1)n},\qquad C_m' = \frac12 \vS'_{m-1}{}^m.
\ee
From the dominant evolution operators~\eqref{Adom-Bdom}, the linearized exponent and velocity equations with all dominant wall terms included are
\be\label{linear-billiard-all}
\del_t \va'= \vb',\qquad
\del_t \vb'= 2 \sum_A W_A\Bigl(2C_AC_A'-2C_A^2 w_A\cdot\va'\Bigr)w_A+ \lin^2_{2;2}.
\ee
We identify wall forms and vectors using $G$. We denote by $f_b$ the terms left after removing the active wall contribution, including its $C_A'$ term. During a Kasner epoch $f_b$ is the entire right-hand side. We estimate it in~\autoref{lem:linearized-wall-remainder} below. In the billiard gauge $\vL'/\vL=-\vaptot$. The Hamiltonian constraint, in its dominant--subdominant decomposition, gives
\be
2G(\vb,\vb')+4\sum_A W_A C_A(C_A'-C_A w_A\cdot\va')+ \lin^2_{2;2}=0.
\ee
In particular, $G(\vb,\vb')$ is small in a Kasner epoch, in the sense of~\autoref{lem:linearized-wall-remainder} below. The energy estimate of~\autoref{sec:linearized-energy} also uses the linearized momentum constraint.

\paragraph{Normal and tangential dynamics.}
Since $w_A\cdot w_A=2$, projecting~\eqref{linear-billiard-all} onto the normal gives
\bse\label{linearized-normal-bounce}
\be
w_A\cdot\del_t\va'=w_A\cdot\vb',\qquad w_A\cdot\del_t\vb'=-8 C_A^2W_A(w_A\cdot\va'-C_A'/C_A)+w_A\cdot f_b.
\ee
Here $w_A\cdot\del_t\va=w_A\cdot\vb$, $\mathfrak r=w_A\cdot\del_t\vb-4C_A^2W_A$ and $\mathfrak r'=w_A\cdot f_b$. For the tangential components we obtain
\be
 \del_t(P_A\va')=P_A\vb',\qquad \del_t(P_A\vb')=P_A f_b .
\ee
\ese
In the frozen normal equations we may replace $C_A^0\ne0$ by $|C_A^0|$ since this preserves its square and logarithmic derivative. We keep the signed coefficient in the frame and shear equations.

\begin{lemma}[Linearization of a reference single-wall trajectory]\label{prop:single-wall-linear-profile}
For the frozen profile with $C_A^0\ne0$ and $X=\mu_\diamond(t-t_\diamond)$, one has at fixed $t$
\be
\begin{aligned}
 w_A\cdot\va_{\rm fro}'&=\frac{C_A^{0\prime}}{C_A^0}-\frac{\mu_\diamond'}{\mu_\diamond}+\tanh X\,X',\\
 w_A\cdot\vb_{\rm fro}'&=\mu_\diamond'\tanh X+\mu_\diamond\cosh^{-2}X\,X',\\
 X'&=(t-t_\diamond)\mu_\diamond'-\mu_\diamond t_\diamond'.
\end{aligned}
\ee
In particular, the asymptotic velocity variations satisfy the reflection law $\vb_{\rm fro}'{}^+=R_A\vb_{\rm fro}'{}^-$. For fixed $t$, one also has
\be
\|w_A\cdot\vb_{\rm fro}'\|_K\leq\|\mu_\diamond'\|_K\|\tanh X\|_K + \|\mu_\diamond\|_K\|\cosh^{-2}X\|_K \big(\|t-t_\diamond\|_K\|\mu_\diamond'\|_K+\|\mu_\diamond\|_K\|t_\diamond'\|_K\big).
\ee
The contribution of the variation of the turning time to the normal velocity decays pointwise as $\cosh^{-2}X$ away from the turn.
\end{lemma}

\begin{proof}
At fixed $t$ we vary the normal position $\log((2|C_A^0|/\mu_\diamond)\cosh X)$ and the normal velocity $\mu_\diamond\tanh X$ to obtain the first two formulas. We then apply the product inequality. The tangential velocity is constant. Taking the two limits $X\to\pm\infty$ in the velocity variation gives the reflection.
\end{proof}

At a finite time with $X\ne0$ we use $|\tanh X-\operatorname{sgn}X|\leq2e^{-2|X|}$ and $\cosh^{-2}X\leq4e^{-2|X|}$ to obtain
\be
|w_A\cdot\vb_{\rm fro}'- (\operatorname{sgn}X)\mu_\diamond'|\lesssim
e^{-2|X|} \bigl((1+|X|)|\mu_\diamond'| + \mu_\diamond^2|t_\diamond'|\bigr).
\ee
At times on opposite sides of the turn, the two errors add in the reflection estimate. To express them in terms of the entrance data we set $y_{\rm fro}=w_A\cdot\va_{\rm fro}'-C_A^{0\prime}/C_A^0$. Differentiating the conserved normal energy and the identity $X=\mu_\diamond(t-t_\diamond)$ at fixed time, we obtain
\be
\begin{aligned}
\mu_\diamond'&= \tanh X\,w_A\cdot\vb_{\rm fro}'- \mu_\diamond\cosh^{-2}X\,y_{\rm fro},\\
- \mu_\diamond^2t_\diamond'&= \mu_\diamond(\tanh X+X\cosh^{-2}X)y_{\rm fro}
-(X\tanh X-1)w_A\cdot\vb_{\rm fro}'.
\end{aligned}
\ee
In particular, at the entrance, $|\mu_\diamond'|\lesssim |w_A\cdot\vb_{\rm fro}'| + \mu_\diamond|y_{\rm fro}|$ and $\mu_\diamond^2|t_\diamond'|\lesssim (1+|X|)|w_A\cdot\vb_{\rm fro}'| + \mu_\diamond|y_{\rm fro}|$. Hence estimating the tail of the velocity variation does not require estimating the turning time separately.

\paragraph{Comparison with the linearized Einstein equation.}
We match the position, velocity, active coefficient and their variations at $t_i=t_{2q+1}$ and set
\be
k_A(t)\coloneqq 8(C_A^0)^2e^{-2w_A\cdot\va_{\rm fro}(t)}
= 2 \mu_\diamond^2 \cosh^{-2}X .
\ee
For the actual solution put $y=w_A\cdot\va'-C_A^{0\prime}/C_A^0$. By~\eqref{linearized-normal-bounce}, we obtain
\be
\del_t y=w_A\cdot\vb',\qquad w_A\cdot\del_t\vb'=-k_A y+f_2,
\ee
where
\be
\begin{aligned}
f_2 \coloneqq{} & (k_A-8C_A^2W_A)y+8 C_A^2 W_A(C_A'/C_A-C_A^{0\prime}/C_A^0)
+w_A\cdot f_b .
\end{aligned}
\ee
To apply~\autoref{prop:rolling-bounce-comparison} and the increment bound for $C_A$ we use
\be
\begin{aligned}
|C_A^2W_A-(C_A^0)^2 e^{-2w_A\cdot\va_{\rm fro}}|
& \leq W_A|C_A^2-(C_A^0)^2| +(C_A^0)^2|W_A-e^{-2w_A\cdot\va_{\rm fro}}|,\\
|C_A'/C_A-C_A^{0\prime}/C_A^0|
& \leq \frac{|C_A'-C_A^{0\prime}|}{|C_A|}
+ \frac{|C_A^{0\prime}|\,|C_A-C_A^0|}{|C_A C_A^0|}.
\end{aligned}
\ee
These estimates avoid division by $\mu_\diamond$ on a finite interval.

\begin{proposition}[Linearized normal evolution along a frozen bounce]\label{prop:linear-bounce-comparison}
\label{lem:linear-bounce-kernel}
For $s\leq t$ in the same bounce, let $\mathcal M(t,s)$ denote the evolution matrix for $\del_t^2y=-k_A y$ in the variables $(y,\del_t y)$ along the frozen profile. At fixed times one has the following estimates.
\bei
\item The evolution matrix satisfies
\be
\aligned
 |\mathcal M_{11}| +|\mathcal M_{22}|& \lesssim 1+ \mu_\diamond(t-s), & |\mathcal M_{12}|& \lesssim t-s,\\
 |\mathcal M_{21}|& \lesssim\mu_\diamond\min(1,\mu_\diamond(t-s)).
\endaligned
\ee
\item With matching entrance data at $t_i=t_{2q+1}$, one has
\be
\aligned
 \|w_A\cdot(\va'-\va_{\rm fro}')\|_K(t)&\leq \int_{t_i}^t\|\mathcal M_{12}(t,s)\|_K\|f_2(s)\|_K\,ds,\\
 \|w_A\cdot(\vb'-\vb_{\rm fro}')\|_K(t)&\leq \int_{t_i}^t\|\mathcal M_{22}(t,s)\|_K\|f_2(s)\|_K\,ds.
\endaligned
\ee
More precisely, for $i=1,2$ and $0\leq t-s\leq \Delta t$, one has
\be
 \|\mathcal M_{i2}(t,s)\|_K\leq
 C(1+M_0\Delta t)\sum_{j=0}^K
 \frac{1}{j!}\,\bigl(C\Delta t\int_s^t\|k_A(v)\|_{\dot{G}^\infty_{s_0,R|K}}\,dv\bigr)^j
 \max(1,\Delta t),
\ee
where $M_0\geq\sup\mu_\diamond$ and $s_0$ denotes the Gevrey order. At order zero one has
\be
\aligned
 |w_A\cdot(\va'-\va_{\rm fro}')|(t)& \lesssim\int_{t_i}^t(t-s)|f_2(s)|\,ds,\\
 |w_A\cdot(\vb'-\vb_{\rm fro}')|(t)& \lesssim\int_{t_i}^t(1+ \mu_\diamond(t-s))|f_2(s)|\,ds.
\endaligned
\ee
For comparison, one also has the scaled estimate
\be
|w_A\cdot(\va'-\va_{\rm fro}')| + \mu_\diamond^{-1}|w_A\cdot(\vb'-\vb_{\rm fro}')| \lesssim (1+|X(t)|)\int_{t_i}^t(1+|X(s)|)\mu_\diamond^{-1}|f_2(s)|\,ds.
\ee
\item The tangential errors in velocity and position are bounded in $\|\cdot\|_{K,\eta}$ by the integrals of the paired norm of the vector remainder with kernels $C_n$ and $C_n(t-s)$, respectively. For the pointwise linearization these bounds are $C_n\int_{t_i}^t |f_b(s)|\,ds$ and $C_n\int_{t_i}^t(t-s)|f_b(s)|\,ds$, respectively.
\eei
\end{proposition}

\begin{proof}
\bse
\noindent{\bf 1. \it Normal variations.}
The two functions $\tanh X$ and $X\tanh X-1$ solve the homogeneous normal equation $\del_X^2 y+2 \cosh^{-2}X\,y=0$. In the scaled variables $(y,\del_t y/\mu_\diamond)$ the fundamental matrix is
\be
\begin{pmatrix}
\tanh X & X\tanh X-1\\
\cosh^{-2}X & \tanh X+X\cosh^{-2}X
\end{pmatrix}.
\ee
Its determinant is $1$. Denote $Y= \mu_\diamond(s-t_\diamond)$, $T_X= \tanh X$, $F_X= \cosh^{-2}X$, and similarly for $Y$. Returning to the unscaled variables, we multiply by the inverse matrix at $Y$ to obtain
\be
\aligned
 \mathcal M_{11} &=T_XT_Y+F_Y-(X-Y)T_XF_Y,\\
 \mu_\diamond\mathcal M_{12} &=(X-Y)T_XT_Y+T_X-T_Y,\\
 \mu_\diamond^{-1} \mathcal M_{21} &=F_XT_Y-T_XF_Y-(X-Y)F_XF_Y,\\
 \mathcal M_{22} &=T_XT_Y+F_X+(X-Y)F_XT_Y.
\endaligned
\ee
The first, second, and last expressions give the desired bounds, using $|T_X-T_Y|\leq|X-Y|$. The third right-hand side has a bounded derivative in $X$ for $|X-Y|\leq1$ and vanishes at $X=Y$; it is bounded also for $|X-Y|\geq1$, since $(|X| +|Y|)F_XF_Y\lesssim 1$. For the truncated bound, we commute the fixed-frame derivatives $\ehat_I$ with the normal system. In each commutator the derivatives indexed by a nonempty subsequence of $I$ act on $k_A$ and the remaining derivatives act on the first component. In the norm of order $K$, the resulting source is bounded by $\|k_A\|_{\dot{G}^\infty_{s_0,R|K}}$ times the first component norm through order $K-1$, by the ordered product rule. Each insertion into that component costs at most $C\Delta t$ by the bound on $\mathcal M_{12}$, including the initial propagation from the second coordinate. For the second component the last propagation costs at most $C(1+M_0\Delta t)$ instead. Iteration stops after $K$ insertions, and the ordered time simplex gives $1/j!$. The differences of the variations have zero incoming data. Variation of constants yields the unscaled estimates, and the scaled estimate follows from the bound $C(1+|X|)$ for the original fundamental matrix and its inverse.
\ese
\vskip.2cm
\noindent{\bf 2. \it Tangential variations.}
For the nonlinear solution the same two tangential estimates hold with $f_b$ replaced by the signed remainder in the velocity equation, since $P_Aw_A=0$ and the entrance data agree. Integration of the tangential linearized bounce equations~\eqref{linearized-normal-bounce} yields the remaining two bounds.
\end{proof}

\paragraph{The frozen flow and its first two derivatives.}
We can use the preceding fundamental matrix directly along the actual trajectory, without first estimating the difference of the two restoring coefficients. Put $c=\log|C_A|$, $Y=(w_A\cdot\va-c,w_A\cdot\vb)$, and denote by $\Psi_d$ the flow for a duration $d$ of the system $\del_t Y=(Y_2,4e^{-2Y_1})$ with $c$ constant. Along the actual trajectory the normal equation reads
\be
\del_t Y=(w_A\cdot\vb,4C_A^2W_A)+g,\qquad g\coloneqq(- \del_t c,\mathfrak r),\qquad \mathfrak r\coloneqq w_A\cdot\del_t \vb-4C_A^2W_A.
\ee
We keep the coordinate times fixed when taking the variation. With $f_b$ as in~\eqref{linear-billiard-all}, the variation of the source in this equation is
\be
g'=(-\del_t c',\ w_A\cdot f_b).
\ee

\begin{proposition}[Finite-time comparison with the frozen normal flow]\label{prop:linear-frozen-flow}
On $[t_{2q+1},t_{2q+2}]$ assume $C_A\ne0$ and let $\Delta t\geq t_{2q+2}- t_{2q+1}$ and $M_0\geq\sup ((w_A\cdot\vb)^2 +4C_A^2W_A)^{1/2}$. Let $Y_{\rm fro}$ and $Y_{\rm fro}'$ denote the locally frozen solution and its variation issued from $Y(t_{2q+1})$ and $Y'(t_{2q+1})$, respectively. For any $t$ in this interval, one has
\be
\begin{aligned}
|Y-Y_{\rm fro}|(t)& \lesssim (1+M_0)(1+\Delta t)\int_{t_{2q+1}}^t |g|\,ds,\\
|Y'-Y'_{\rm fro}|(t)& \lesssim (1+M_0)(1+\Delta t)\int_{t_{2q+1}}^t |g'|\,ds
  +(1+M_0)^4(1+\Delta t)^3\int_{t_{2q+1}}^t |g|\,|Y'|\,ds .
\end{aligned}
\ee
At any truncation order, with all functions in the integrands evaluated at time $s$, one has
\be
\aligned
 \|Y-Y_{\rm fro}\|_K(t)&\lesssim\int_{t_{2q+1}}^t\|D\Psi_{t-s}(Y)\|_K\|g\|_K\,ds,\\
 \|Y'-Y'_{\rm fro}\|_K(t)&\lesssim\int_{t_{2q+1}}^t\Big(\|D\Psi_{t-s}(Y)\|_K\|g'\|_K+\|D^2\Psi_{t-s}(Y)\|_K\|Y'\|_K\|g\|_K\Big)\,ds.
\endaligned
\ee
The propagator bounds use an upper bound on $\mu$ and remain uniform as the normal speed tends to zero. They hold on every initial subinterval with $\Delta t$ replaced by its duration and $M_0$ taken over that subinterval.
\end{proposition}

\begin{proof}
\bse
For the frozen system the quantity $\mu^2=(w_A\cdot\vb_{\rm fro})^2+4e^{-2(w_A\cdot\va_{\rm fro}-c)}$ is constant. By~\autoref{lem:linear-bounce-kernel} we have $|D\Psi_d|\lesssim(1+ \mu)(1+d)$. The second variation has zero initial data. Its only forcing term is the product of the first components of the two first variations multiplied by $16e^{-2(w_A\cdot\va_{\rm fro}-c)}$ in the velocity equation. Applying variation of constants and the preceding bound to all three propagators, we obtain
\be
|D^2 \Psi_d|\lesssim (1+ \mu)^3(1+d)^3\int_0^d 16e^{-2(w_A\cdot\va_{\rm fro}(s)-c)} \,ds
\lesssim (1+ \mu)^4(1+d)^3.
\ee
Here the integral equals $4$~times the change of the normal velocity and is at most $8\mu$. It remains to differentiate $\Psi_{t-s}(Y(s))$ with respect to $s$. The terms from the frozen equation cancel by the flow property, yielding
\be
Y(t)-Y_{\rm fro}(t)= \int_{t_{2q+1}}^t D\Psi_{t-s}(Y(s))g(s) \, ds .
\ee
Its variation is the integral of $D\Psi_{t-s}(Y)g'+D^2 \Psi_{t-s}(Y)[Y',g]$. The product inequality gives the truncated bounds. For explicit control of the kernels let $p(v)$ be the first component of $\Psi_v(Y(s))$. The argument of~\autoref{prop:linear-bounce-comparison} applies with $k_A=8e^{-2p}$, with either initial column. In a term with $j\geq1$ differentiated coefficients, the initial and final propagators each cost at most $C(1+M_0)(1+\Delta t)$. The $j-1$ intermediate propagators act from the second coordinate to the first and cost at most $C\Delta t$ each. Including the undifferentiated term and using the volume of the ordered time simplex, we obtain the following bound in $\|\cdot\|_K$ for every first derivative matrix on the frozen segment, also for $\Delta t<1$.
\be
 L=C(1+M_0)^2(1+\Delta t)^2\sum_{j=0}^K
 \frac{1}{j!}\,\bigl(8C(1+\Delta t)\int_0^{t-s}\|e^{-2p(v)}\|_{\dot{G}^\infty_{s_0,R|K}}\,dv\bigr)^j.
\ee
With $s_0$ denoting the Gevrey order, the second variation formula yields
\be
 \|D^2\Psi_{t-s}(Y(s))\|_K\lesssim L^3\int_0^{t-s}16\|e^{-2p(v)}\|_K\,dv .
\ee
\ese
These estimates keep the spatial variation of the frozen coefficients at the same radius.
\end{proof}

The tangential components are recovered by integrating the projected source once for the velocity and twice for the position. The exponent errors in the original normal coordinates also contain $c(t)-c(t_{2q+1})$ and $c'(t)-c'(t_{2q+1})$, respectively. We use the bounds $\Phi_2^{\mathrm{bou}}$ and $\Phi_2^{\mathrm{bou}}\mathcal V_2$ for $\del_t C_A$ and $\del_t C_A'$ from~\autoref{lem:linearized-wall-remainder} below and the identity $\del_t c'=(\del_t C_A')/C_A-C_A'(\del_t C_A)/C_A^2$ to obtain
\be
\begin{aligned}
|g|& \lesssim \Phi_2^{\mathrm{bou}}(1+|C_A|^{-1}),\qquad
|g'| \lesssim \Phi_2^{\mathrm{bou}}(1+|C_A|^{-1}+C_A^{-2})\mathcal V_2.
\end{aligned}
\ee
The bounds involve no inverse power of the normal speed. The factors involving $C_A^{-1}$ still require control of the wall coefficient. If the last coefficient $(1+M_0)^4(1+\Delta t)^3\int |g|\,ds$ in the second estimate, including its implied constant, is less than $1/2$, the contribution of $Y'$ there can instead be absorbed by taking the supremum of the estimate and using the bound on $Y'_{\rm fro}$.

\paragraph{Recovery of the original variables.}
We first identify the denominator in each change of variables. By~\autoref{lem:rolling-wall-separation}, throughout a bounce $w_A\cdot\va\leq3\hsub/4<\fsub(\vatot)$. Ridge separation rules out a different wall in the first alternative of~\eqref{std-rolling-fun}. In either alternative we therefore have
\be
 |C_A|\geq e^{-\hstop},\qquad 2C_1=\vT^1{}_{(n-1)n},\qquad 2C_m=\vS_{m-1}{}^m\quad(m\geq2).
\ee
The signed coefficient occurs in $\widetilde\vb_A=(w_A\cdot\vb)/(2C_A)$. By~\eqref{eq:single-wall-inverse} and the product rule we have
\be
\aligned
 \|1/C_A\|_K&\leq e^{\hstop}\sum_{j=0}^K
 \frac{1}{(j!)^{s-1}}\,\bigl(e^{\hstop}\|C_A\|_{\dot{G}^\infty_{s,R|K}}\bigr)^j,\\
 2\|\widetilde\vb_A\|_{K,\eta}
 &\leq\|w_A\cdot\vb\|_{K,\eta}
 \big(\|1/C_A\|_K+\eta\|1/C_A\|_K^2\|C_A'\|_K\big).
\endaligned
\ee
If $e^{\hstop}\|C_A\|_{\dot{G}^\infty_{s,R|K}}\leq1/2$, the first bound is at most $2e^{\hstop}$. This follows at any radius $R\leq R_\infty$ with $2e^{\hstop}(R/R_\infty)\|C_A\|_{\dot{G}^\infty_{s,R_\infty|K}}\leq1$. We keep the finite sum when using the original radius.

For the exponents and velocities we use the normal profile and its error in~\autoref{prop:linear-bounce-comparison}. At a gravitational wall only the shear requires a correction among the shear, torsion and frame components. We subtract $\widetilde\vb_1\mathcal T_i{}^j+\mathcal D_i{}^j(\widetilde\vb_1)$ from the localized shear. With $L=\|\widetilde\vb_A\|_{K,\eta}$ and $D=\max_l\|\ehat_l\widetilde\vb_A\|_{K,\eta}$, we thus obtain
\be
 \|\vS-\vS^{\loc}\|_{K,\eta}
 \lesssim_n L\|\vT\|_{K,\eta}+D\|\ve\|_{K,\eta}.
\ee
On a symmetry bounce put $p=m-1$ and $P=\ve^{\loc}$. The inverse is the opposite shear of the frame. More precisely, we have
\be
\aligned
 \ve_i&=P_i+\delta_{im}\widetilde\vb_m P_p,\\
 \vS_i{}^j&=(\vS_i{}^j)^{\loc}+
 \widetilde\vb_m\big(\delta_{im}(\vS_p{}^j)^{\loc}-\delta_{jp}(\vS_i{}^m)^{\loc}\big),\qquad i<j .
\endaligned
\ee
Indeed, the equations for the two shear entries on the right, whenever present, have no contribution from the active wall. For the torsion we apply~\autoref{lem:local-symmetry-torsion} to $P$ with parameter $-\widetilde\vb_m$. The quadratic term keeps its sign. Taking the paired norms yields
\be
\aligned
 \|(\ve-P,\vS-\vS^{\loc})\|_{K,\eta}
 &\lesssim_n L\|(P,\vS^{\loc})\|_{K,\eta},\\
 \|\vT-\vT^{\loc}\|_{K,\eta}
 &\lesssim_n (L+L^2)\|\vT^{\loc}\|_{K,\eta}+D\|P\|_{K,\eta}.
\endaligned
\ee
For the linearization we take the terms of degree one in $\eta$ in these product estimates. Only the differentiated corrections require $D$, which is bounded by $(K+1)^s\|\widetilde\vb_A\|_{K+1,\eta}/R$ by shifting the last index of each ordered multi-index. These bounds apply at intermediate times and at both endpoints.

\paragraph{Comparison of the shear, torsion and frame with the frozen solution.}
We compare with~\autoref{def:frozen-single-wall} at fixed times, keeping the spatial derivatives of the active source. The localized torsion requires bounds through order $K+3$ (see \autoref{subsec:commuted-equations}). Write $b=2C_AW_A$, $b_{\rm fro}=2C_A^{\rm fro}W_A^{\rm fro}$, and let $Z$ collect $\vS,\vT$ and the components of $\ve$ in the fixed frame $\ehat$. As in the proof of~\autoref{prop:rolling-bounce-comparison}, the active algebraic terms have the form $bLZ$, where $L$ is constant and $L^3=0$. The remaining active terms are fixed linear combinations of $\ve_i b$. We denote the collection of these terms by $D$ and the discarded terms by $R$. The frozen equation has the same form with $R=0$. In particular, $D_{\rm fro}$ uses $\ve_i^{\rm fro} b_{\rm fro}$, with the spatial dependence of the entrance data kept.

Writing $\delta Z=Z-Z_{\rm fro}$ and likewise for $b$ and $D$, we subtract the equations and then vary at fixed time to obtain
\be
\aligned
 (\del_t-b_{\rm fro}L)\delta Z&=R+\delta b\,LZ+\delta D,\\
 (\del_t-b_{\rm fro}L)\delta Z'&=R'+\delta b'\,LZ+\delta b\,LZ'+b_{\rm fro}'L\delta Z+\delta D'.
\endaligned
\ee
Here $\delta Z'$ denotes $Z'-Z_{\rm fro}'$, and $(\ve_i b)'=\ve_i'b+\ve_i b'$. The two differences vanish at the entrance $t_i$. As in~\autoref{prop:rolling-bounce-comparison}, $L\delta D=L\delta D^\prime=0$, since the algebraic action is fixed. The propagator $\exp(L\int_s^t b_{\rm fro})$ therefore leaves these sources unchanged. The bound $\int_{t_i}^t|b_{\rm fro}|\,ds\leq\mu_\diamond/|C_A^{\rm fro}|$ gives
\be
\aligned
 |\delta Z(t)|&\lesssim_n\Big(1+\frac{\mu_\diamond}{|C_A^{\rm fro}|}\Big)^2
\int_{t_i}^t\big(|R|+|\delta b|\,|Z|\big)\,ds+\int_{t_i}^t|\delta D|\,ds,\\
 |\delta Z'(t)|&\lesssim_n\Big(1+\frac{\mu_\diamond}{|C_A^{\rm fro}|}\Big)^2
\int_{t_i}^t\big(|R'|+|\delta b'|\,|Z|+|\delta b|\,|Z'|+|b_{\rm fro}'|\,|\delta Z|\big)\,ds\\
 &\quad +\int_{t_i}^t|\delta D'|\,ds.
\endaligned
\ee
The spatial differences $\delta D,\delta D'$ occur only in the shear and torsion equations. Up to any observation time $t$ we use~\autoref{prop:linear-frozen-flow} with $\Delta t=t-t_i$ to obtain
\be
|Y'(t)|\lesssim {} (1+M_0)(1+{\Delta t})\Bigl(|Y'(t_{2q+1})| + \int_{t_{2q+1}}^t |g'|\,ds\Bigr) +(1+M_0)^4(1+{\Delta t})^3\int_{t_{2q+1}}^t |g|\,|Y'|\,ds .
\ee
All the frame, shear and torsion comparisons above also hold with $|\cdot|$ replaced by $\|\cdot\|_{K,\eta}$ in the first integral estimate for $\delta Z$, provided the propagation factor is replaced by
\be
 C_n\Big(1+\int_{t_i}^t\|b_{\rm fro}(s)\|_{K,\eta}\,ds\Big)^2.
\ee
Indeed we apply the product inequality to the three terms of the polynomial propagator before integrating. Its linear term accounts for the variation of $b_{\rm fro}$, while $\delta D'$ includes the variation of the differentiating frame. For $Y$ the same truncated comparison follows from~\autoref{prop:linear-frozen-flow}. In the pointwise estimate for $Y'$ the last product on the right is bounded by $|g|(1+|C_A|^{-1})C_n\mathcal V_2$, and the original exponent variation is recovered by adding $C_A'/C_A$ to the first component. The right-hand side is meaningful for every finite duration, even if the exit time never exists. Together with~\autoref{prop:linear-integrated-STe} below this gives pointwise estimates also on the last passage of a finite slab.

\subsection{Reflection at fixed times and estimates on an unfinished bounce}
\label{subsec:reflection-transversality}

\paragraph{Normal energy and reflection at fixed times.}
The initial Kasner condition~\eqref{eq:initial-kasner-cut} excludes an initial partial bounce. We first compare velocities at fixed times with opposite signs. We then use the two switching levels to control the magnitudes of the normal velocities.
We work directly with the normal energy of the actual trajectory. With $C=C_A$ and $W=W_A$, we set
\be
F_A\coloneqq4 C^2W,\qquad \mathcal I_A\coloneqq\mu^2=(w_A\cdot\vb)^2+F_A,\qquad \mathfrak r=w_A\cdot\del_t\vb-4C_A^2W_A.
\ee
Here $\mathfrak r$ is the projection onto $w_A$ of the signed remainder in the velocity equation, so $\mathfrak r'=w_A\cdot f_b$ on the bounce. The same normal equations apply if the interval is extended to fixed slices in the preceding and following Kasner epochs, provided we keep the active force $F_A$ explicitly there as well. On these extensions $\mathfrak r'$ is the projection of the variation of the remaining terms, with the contribution of wall $A$ removed from the Kasner source. By~\autoref{lem:linearized-wall-remainder} below, on the bounce we have $|\mathfrak r|+|\del_t C|\lesssim \Phi_2^{\mathrm{bou}}$ and $|\mathfrak r'|+|\del_t C'|\lesssim \Phi_2^{\mathrm{bou}}\mathcal V_2$. On either Kasner segment we use $\Phi_2^{\mathrm{Kas}}$ in place of $\Phi_2^{\mathrm{bou}}$. Here and below we restrict to portions where $C>0$. In particular, $|w_A\cdot\vb'|+|w_A\cdot\va'|+|C'|\lesssim_n\mathcal V_1$. Only the endpoint velocities enter the denominators below.

\begin{lemma}[Error in the reflection law for the normal velocity]\label{prop:linear-normal-reflection}
Consider fixed times of entry and exit of such a passage, denoted by $t_i,t_e$. Assume that $w_A\cdot\vb(t_i)<0<w_A\cdot\vb(t_e)$. Then one has
\be
\begin{aligned}
|\del_t \mathcal I_A|& \lesssim \Phi_2^{\mathrm{bou}}(|w_A\cdot\vb| +F_A/|C|),\\
|\del_t \mathcal I_A'|& \lesssim \Phi_2^{\mathrm{bou}}\mathcal V_2
\big(1+|w_A\cdot\vb| +F_A(|C|^{-1}+C^{-2})\big).
\end{aligned}
\ee
In terms of the increments of the energy and its variation, the normal reflection error at the endpoints satisfies
\be
\begin{aligned}
|w_A\cdot(\vb(t_e)+\vb(t_i))| & \leq
\frac{|\mathcal I_A(t_e) - \mathcal I_A(t_i)| +F_A(t_i)+F_A(t_e)}{w_A\cdot(\vb(t_e)-\vb(t_i))},\\
|w_A\cdot(\vb'(t_e)+\vb'(t_i))| & \leq\frac{|\mathcal I_A'(t_e) - \mathcal I_A'(t_i)| +|F_A'(t_e)| +|F_A'(t_i)|}{2w_A\cdot\vb(t_e)}\\
 &\quad+ \frac{|w_A\cdot(\vb(t_e)+\vb(t_i))|}{w_A\cdot\vb(t_e)}|w_A\cdot\vb'(t_i)|.
\end{aligned}
\ee
In the paired norm~\eqref{eq:local-pair-norm}, with the same truncation $K$ for $\vb$ and $\vb'$, one has
\bel{eq:normal-cut-defect}
\aligned
 &\|\del_t\mathcal I_A\|_{K,\eta}
 \leq 2\|w_A\cdot\vb\|_{K,\eta}\|\mathfrak r\|_{K,\eta}
 +8\|C\|_{K,\eta}\|W_A\|_{K,\eta}\|\del_t C\|_{K,\eta},\\
 &\|w_A\cdot(\vb(t_e)+\vb(t_i))\|_{K,\eta}\\
 &\leq\Big\|\frac{1}{w_A\cdot(\vb(t_e)-\vb(t_i))}\Big\|_{K,\eta}
 \Big(\int_{t_i}^{t_e}\|\del_t\mathcal I_A\|_{K,\eta}\,dt+
 \sum_{t\in\{t_i,t_e\}}\|F_A(t)\|_{K,\eta}\Big).
\endaligned
\ee
Here the sign assumptions are imposed on the entire final slice. One estimates the inverse by~\eqref{eq:single-wall-inverse} whenever the speed difference has a positive uniform lower bound. Here $F_A' = 2F_A(C'/C-w_A\cdot\va')$, and the energy increments are bounded by integrating the preceding estimates with $dt$.
\end{lemma}

\begin{proof}
\bse
The unprimed equations give the cancellation
\be
\del_t \mathcal I_A= 2(w_A\cdot\vb)\mathfrak r+2F_A\del_t  C/C.
\ee
Varying this identity at fixed coordinate time yields
\be
\del_t \mathcal I_A' = 2(w_A\cdot\vb')\mathfrak r+2(w_A\cdot\vb)\mathfrak r'
+2F_A\Bigl(\frac{\del_t  C'}C- \frac{(\del_t  C)C'}{C^2}
+2 \Bigl(\frac{C'}C-w_A\cdot\va'\Bigr)\frac{\del_t  C}C\Bigr).
\ee
The paired product bound applied to the first identity gives the truncated energy estimate, since $F_A/C=4CW_A$. For the endpoint estimate we use the exact quotient
\be
 w_A\cdot(\vb(t_e)+\vb(t_i))=
 \frac{\mathcal I_A(t_e)-\mathcal I_A(t_i)-F_A(t_e)+F_A(t_i)}{w_A\cdot(\vb(t_e)-\vb(t_i))} .
\ee
We vary at fixed times before applying the product bound, so no differentiation of the turning time occurs. Estimating the right-hand sides by the source bounds proves the first assertion. For the unprimed reflection error subtract the two identities $(w_A\cdot\vb)^2= \mathcal I_A-F_A$ and divide by $w_A\cdot(\vb(t_e)-\vb(t_i))>0$. For the primed defect use the identity $\mathcal I_A' = 2(w_A\cdot\vb)(w_A\cdot\vb')+F_A'$ at the two endpoints and write $2(w_A\cdot\vb(t_e))(w_A\cdot(\vb'(t_e)+\vb'(t_i)))$ in terms of their difference. This gives the last bound.
\ese
\end{proof}

\paragraph{Normal speeds from the change of height.}
The two switching levels give lower bounds on the normal speed at both ends of a complete passage. We need small variation of $\mu$ and a small wall potential at entry. For sufficiently late complete passages these conditions follow from the duration bound and the decay of the discarded terms (see the proof of~\autoref{cor:free-velocity-derivatives} below). We use the spatial fluctuation estimate of~\autoref{lem:rolling-wall-separation} as explained after~\autoref{lem:standard-to-pointwise-rolling}. On earlier passages we require the estimates below explicitly to apply this proposition.

\begin{proposition}[Lower bounds on both normal speeds for a complete passage]\label{prop:linear-depth}
Consider $[t_i,t_e]=[t_{2q+1},t_{2q+2}]$ with $d=t_e-t_i>0$, $H=\hsub(t_e)$ and the initial Kasner condition~\eqref{eq:initial-kasner-cut}. Assume the spatial fluctuation condition~\eqref{equa-spa-flucta} and, along the line under consideration, the following \niceword{smallness conditions for the normal dynamics}
\bel{eq:normal-passage-test}
 \int_{t_i}^{t_e}(|\mathfrak r|+2e^{-w_A\cdot\va}|\del_t C_A|)\,dt\leq\frac{H}{48d},
 \qquad 2|C_A(t_i)|e^{-w_A\cdot\va(t_i)}\leq\frac{H}{48d}.
\ee
Then one has
\be
 w_A\cdot\vb(t_e)\geq\frac H{8d},\qquad |w_A\cdot\vb(t_i)|\geq\frac H{12d},\qquad
 \inf_{[t_i,t_e]}\mu\geq\frac H{12d}.
\ee
For a \emph{direct passage}, $w_A\cdot\vb(t_i)>0$, one has $w_A\cdot\vb(t)\geq H/(16d)$ throughout the passage. For a \emph{reflection}, $w_A\cdot\vb(t_i)<0$, a minimum of the height occurs at an interior time $s_q$ with $w_A\cdot\va(s_q)\leq\log(24d|C_A(s_q)|/H)$. When the assumptions hold on the entire connected final ball the entrance sign is constant there.
\end{proposition}
The comparison of the two heights requires a complete passage. The estimate in~\autoref{prop:moving-entrance} uses the preceding flight instead.

\begin{proof}
\bse
By the two switching levels, spatial fluctuation and monotonicity of $\hsub$ we have
\be
 w_A\cdot(\va(t_e)-\va(t_i))\geq\frac7{12}H-\frac5{12}\hsub(t_i)\geq\frac H6 .
\ee
Thus $w_A\cdot\vb\geq H/(6d)$ somewhere. Since $w_A\cdot\del_t\vb=4C_A^2W_A+\mathfrak r$, its subsequent decrease is at most $H/(48d)$. Where $\mu>0$, the normal energy identity gives
\be
 |\del_t\mu|=\frac{|(w_A\cdot\vb)\mathfrak r+4C_AW_A\del_t C_A|}{\mu}
 \leq |\mathfrak r|+2e^{-w_A\cdot\va}|\del_t C_A|.
\ee
This bound holds almost everywhere since $\mu$ is the Euclidean norm of $(w_A\cdot\vb,2C_Ae^{-w_A\cdot\va})$ and its derivative vanishes almost everywhere on its zero set. Consequently $\mu\geq7H/(48d)$ throughout, and $|w_A\cdot\vb(t_i)|\geq\mu(t_i)-2|C_A(t_i)|e^{-w_A\cdot\va(t_i)}$. The bound for positive entrance velocity follows by integration. For negative entrance velocity we use $\mu(s_q)=2|C_A(s_q)|e^{-w_A\cdot\va(s_q)}$ at the minimum. Continuity gives the last assertion.
\ese
\end{proof}

Both inequalities in~\eqref{eq:normal-passage-test} apply in either case. The sign of the incoming velocity decides which map to use. On a direct passage the height never falls below its entrance value, so the active bracket is bounded by $e^{-\hsub(t_i)/2}$. We integrate the acceleration directly and use the identity map. On a reflection we use the reflection law. In either case, at the preceding Kasner start we have $|w_A\cdot\vb(t_b)|\geq H/(24d)$ whenever $\|w_A\cdot(\vb(t_i)-\vb(t_b))\|_\infty\leq H/(24d)$. On an unfinished passage we compare at the observation time without using any exit estimate.

\paragraph{Bounds for the discarded terms.}
We conclude by verifying the source estimates used in both comparisons. The same exponential factors occur in the nonlinear equations and in their variations.
\begin{lemma}[Bounds on the discarded wall terms]\label{lem:linearized-wall-remainder}
Assume the rolling bounds at order $2$ and the wall separation of~\autoref{lem:rolling-wall-separation}. In the evolution equations for $\vb',\vS',\vT',\ve'$, let the sources consist of the variations of the discarded terms. For $K+2\leq\Kmax$ and the pointwise hypotheses of~\autoref{prop:zpi-rolling}, the nonlinear sources and their linearizations are bounded in $\|\cdot\|_K$ by $C_{n,s}\Phi_{2|K}^{\mathrm{bou}}$ and $C_{n,s}\Phi_{2|K}^{\mathrm{bou}} V_K$ on a bounce. On a Kasner epoch one replaces $\Phi_{2|K}^{\mathrm{bou}}$ by $\Phi_{2|K}^{\mathrm{Kas}}$ of~\autoref{prop:linear-far-wall}. In the frame equation one uses the corresponding $\Phi_{1|K}^{\mathrm{Kas}}$ or $\Phi_{1|K}^{\mathrm{bou}}$, with $K+1\leq\Kmax$ and the variation norms through orders $K+1$ and $K$, respectively.

At order zero, for the nonlinear sources one has the bounds below with $\mathcal V_2$ replaced by $1$. For their variations one has the bounds
\be
\begin{cases}
\Phi_2^{\mathrm{Kas}}(t)\mathcal V_2(t), & \text{during a Kasner epoch},\\
\Phi_2^{\mathrm{bou}}(t)\mathcal V_2(t), & \text{during a gravitational or symmetry bounce},
\end{cases}
\ee
with the error functions in~\eqref{eq:local-kasner-sources} and~\eqref{eq:local-bounce-sources}. For the scalar coefficients of the moving vectors in the frame equation one uses the corresponding order-one error functions and $\mathcal V_1$. Passing to components in the fixed frame costs at most $C_n\Xi_{\ve}$. For nonnegative wall heights the scalar bounds at order $j=1,2$ thus involve at most $C_n\Phi_j$ on a Kasner epoch and $C_n e^{-2\hsub}\Phi_j$ on a bounce.
\end{lemma}

\begin{proof}
For the nonlinear equations the decomposition of~\autoref{sec:approximations} leaves only inactive dominant brackets and subdominant brackets. A variation preserves the exponential factor of every term (cf.~\eqref{calculus-linearization}). This remains true when the differentiated quantity contains a frame derivative of a bracket. During a Kasner epoch all dominant brackets satisfy $W_B\leq e^{-\hsub/2}$. During a bounce we use the factorization in the proof of~\eqref{equa-err-fc}. Even before using the sign of the active height, we may include the active factor in the selected pair whenever it occurs. As its multiplicity is at most three by~\autoref{lem:subdom-brack}, the remaining product is bounded by $(1+M)^2$. The reference factors in each term are bounded by dimensional constants times $\Phi_{2,0}$ (or $\Phi_{1,0}$ for the frame equation), by the rolling bounds~\eqref{equa-allbounds}, since the variation does not increase differential order. In the frame equation we also use $\ve_j'=\sum_i\xi'{}^i_j\ve_i$ and the order-zero frame bound. For the truncated estimates we keep the undifferentiated bracket product in the relative exponential estimate~\eqref{eq:relative-gevrey-exponential-summed}. At each positive order the smaller radius contributes at least one factor $R/R_\infty$ to the seminorm of the exponent. The polynomial coefficient estimate of~\autoref{prop:zpi-rolling} and the count of derivatives in the proof of~\autoref{prop:linear-far-wall} then give the claimed bounds, with order one in place of two for the frame. In particular these high-order estimates keep the full exponential cost even when $R=R_\infty$.
\end{proof}

\paragraph{From the entrance data to the outgoing variables.}
We now state the comparison in the original variables for use in~\autoref{sec:linearized-return-maps}. For the gravitational wall the vector representing $w_1$ has components $\delta^i_1-\delta^i_{n-1}-\delta^i_n$, so $R_1$ subtracts $w_1\cdot V$ from $V^1$ and adds it to both $V^{n-1}$ and $V^n$. For a symmetry wall $R_m$ exchanges $V^{m-1}$ and $V^m$. We apply the reflection only to a passage with opposite normal velocities at the two endpoints. For a direct passage we integrate the acceleration with the identity in place of $R_A$.

\begin{proposition}[Comparison of the original variables at the two ends of a bounce]\label{prop:single-wall-endpoints}
Consider a complete reflection at wall $A$ on $[t_{2q+1},t_{2q+2}]$ under the hypotheses of~\autoref{prop:linear-local-trajectories}, with $w_A\cdot\vb(t_{2q+1})<0<w_A\cdot\vb(t_{2q+2})$ throughout the spatial ball at the exit $t_{2q+2}$. Combining the normal defect in~\eqref{eq:normal-cut-defect} with the tangential acceleration, one obtains
\be
 \|\vb(t_{2q+2})-R_A\vb(t_{2q+1})\|_{K,\eta}
 \lesssim_n\|w_A\cdot(\vb(t_{2q+2})+\vb(t_{2q+1}))\|_{K,\eta}
 +\int_{t_{2q+1}}^{t_{2q+2}} \|P_A\del_t\vb\|_{K,\eta}\,dt .
\ee
For the exponents one has
\be
\aligned
 &\Big\|\va(t_{2q+2})-R_A\big(\va(t_{2q+1})+(t_{2q+2}-t_{2q+1})\vb(t_{2q+1})\big)
 -\log\Big(\frac{|C_A(t_{2q+1})|}{\mu(t_{2q+1})}\Big)w_A\Big\|_{K,\eta}\\
 &\lesssim_n\|\va(t_{2q+2})-\va^+(t_{2q+2})\|_{K,\eta}
 +\|\va(t_{2q+1})-\va^-(t_{2q+1})\|_{K,\eta}
 +(t_{2q+2}-t_{2q+1})\|\vb(t_{2q+1})-\vb^-(t_{2q+1})\|_{K,\eta}\\
 &\qquad+\int_{t_{2q+1}}^{t_{2q+2}}\Big(\|\del_t\va^+-\vb^+\|_{K,\eta}
 +(t_{2q+2}-t)\|\del_t\vb^+\|_{K,\eta}\Big)\,dt .
\endaligned
\ee
At an endpoint with $\pm w_A\cdot\vb\geq0$, the differences between the original and localized variables satisfy
\be
\aligned
 \|\va-\va^\pm\|_{K,\eta}&\lesssim_n\|\log(1+e^{\mp2X})\|_{K,\eta},\\
 \|\vb-\vb^\pm\|_{K,\eta}&\lesssim_n\|\mu\|_{K,\eta}\|e^{\mp2X}\|_{K,\eta}
 \|(1+e^{\mp2X})^{-1}\|_{K,\eta}.
\endaligned
\ee
For any component $f$ of the shear, torsion or frame, let $f^{\loc}$ denote its localized value, equal to $f$ when no correction is made. At every $t_{2q+1}\leq t\leq t_{2q+2}$, including the exit, one has
\be
 \|f(t)-f(t_{2q+1})- (f-f^{\loc})(t)+(f-f^{\loc})(t_{2q+1})\|_{K,\eta}
 \leq\int_{t_{2q+1}}^t\|\del_s f^{\loc}(s)\|_{K,\eta}\,ds .
\ee
In each bound the constant and linear terms give the estimates for the original variables and their linearizations at fixed times.
\end{proposition}

\begin{proof}
\bse
Since $P_A$ and $R_A$ are constant, we have
\be
 \vb(t_{2q+2})-R_A\vb(t_{2q+1})
 =\int_{t_{2q+1}}^{t_{2q+2}}P_A\del_t\vb\,dt
   +\frac{w_A}{2}\big(w_A\cdot(\vb(t_{2q+2})+\vb(t_{2q+1}))\big).
\ee
The same identity holds for the variation. To estimate the normal defect at order zero even at low speeds, set $\Delta_A=\mu-|w_A\cdot\vb|=F_A/(\mu+|w_A\cdot\vb|)$ at the two endpoints. We write $w_A\cdot\vb(t_{2q+2})=\mu(t_{2q+2})-\Delta_A(t_{2q+2})$ and use the opposite sign at $t_{2q+1}$. Differentiating the normal energy gives
\be
 \del_t\mu=\frac{w_A\cdot\vb}{\mu}\,\mathfrak r
   +\frac{2C_A e^{-w_A\cdot\va}}{\mu}\,2e^{-w_A\cdot\va}\del_t C_A .
\ee
The two coefficients have sum of squares one. By Cauchy--Schwarz we obtain
\be
 |w_A\cdot(\vb(t_{2q+2})+\vb(t_{2q+1}))|\leq
 |\Delta_A(t_{2q+1})-\Delta_A(t_{2q+2})|
 +\int_{t_{2q+1}}^{t_{2q+2}}\big(\mathfrak r^2+4W_A|\del_t C_A|^2\big)^{1/2}\,dt .
\ee
This bound involves no inverse normal speed. Also $0\leq\Delta_A\leq\sqrt{F_A}$, and the two endpoint terms cancel for equal endpoint potentials and constant $\mu$. For differentiated estimates we retain the two coefficients inside the norm, or use~\autoref{prop:linear-normal-reflection} at the endpoints. The pointwise unit length does not control their derivatives. For the position we set $d=t_{2q+2}-t_{2q+1}$ and integrate the outgoing branch to obtain
\be
 \va^+(t_{2q+2})-\va^+(t_{2q+1})-d\vb^+(t_{2q+1})
 =\int_{t_{2q+1}}^{t_{2q+2}}\big(\del_t\va^+-\vb^++(t_{2q+2}-t)\del_t\vb^+\big)\,dt .
\ee
At the entrance we substitute $\vb^+=R_A\vb^-$ and $\va^+=R_A\va^-+\log(|C_A|/\mu)w_A$. Subtracting the entrance and exit corrections gives the position estimate, since $R_A$ is fixed under variation. In particular, the variation of the logarithm is $C_A'/C_A-\mu'/\mu$ at the entrance. At each fixed time we have $w_A\cdot\va=\log(2|C_A|/\mu)+\log\cosh X$ and $w_A\cdot\vb=\mu\tanh X$ for the actual solution. The normal differences from the corresponding branch are therefore $\log(1+e^{\mp2X})$ and $\mp2\mu e^{\mp2X}/(1+e^{\mp2X})$. The algebra inequality gives the endpoint bounds. To see the suppression explicitly, put $p=e^{\mp2X}$. Then $\log(1+p)=\int_0^1p/(1+\lambda p)\,d\lambda$ and~\eqref{eq:single-wall-inverse} applies with $m=1$. The relative exponential estimate~\eqref{eq:relative-gevrey-exponential-summed} keeps the factor $\|p\|_\infty$, and $p'=\mp2pX'$ keeps it as well. The last estimate is the integral identity for $f^{\loc}$ and its variation. The corrections are given by~\autoref{def:local-gravity} and~\autoref{def:local-symmetry}, and their time evolution by~\autoref{prop:linear-local-gravity} and~\autoref{prop:linear-local-symmetry}.
\ese
\end{proof}

\paragraph{Estimates on an unfinished bounce.}
Up to any observation time $t$ before the exit, we use the frozen solution with the same wall and entrance data. The estimates of~\autoref{prop:linear-bounce-comparison} and the recovery formulas hold on $\Mcal_t$. For the gravitational shear and the symmetry frame, shear and torsion we obtain
\be
 \|f(t)-f(t_{2q+1})\|_{K,\eta}\leq
 \|(f-f^{\loc})(t)-(f-f^{\loc})(t_{2q+1})\|_{K,\eta}
 +\int_{t_{2q+1}}^t\|\del_v f^{\loc}(v)\|_{K,\eta}\,dv.
\ee
For $\va,\vb$ we evaluate the profile at its current phase, of either sign. We apply~\eqref{eq:mu-relative-bound} only when both entrance tests hold independently of the exit. In~\autoref{sec:linearized-return-maps} we insert a reflection only upon completing the bounce.

On an unfinished interval $[t_{2q+1},t]$ put $d=t-t_{2q+1}>0$ and $h=\hsub(t_{2q+1})/4$. By~\autoref{lem:rolling-wall-separation} and the entrance rule, $w_A\cdot\va(t_{2q+1})\geq h$. We assume on the ball $\Mcal_t$ that
\be
 \|w_A\cdot(\vb(t_{2q+1})-\vb(t_b))\|_\infty+\int_{t_{2q+1}}^t\|\mathfrak r(v)\|_\infty\,dv\leq\frac{h}{4d}.
\ee
Here $\mathfrak r(v)$ in the integral is the normal remainder. The relative normal velocity condition provides a useful alternative on the entire ball. By~\eqref{eq:incoming-log-speed}, each fixed derivative of $\log|w_A\cdot\vb(t_b)|$ of order one is bounded by $C_{\rm in}/R_b$. Integrating along two radial geodesics through the center bounds its oscillation by $2\sqrt n\,C_{\rm in}r(t)/R_b$. If $\sup_{\Mcal_t}|w_A\cdot\vb(t_b)|\leq h/(4d)$, then $w_A\cdot\del_t\vb\geq-|\mathfrak r|$ gives $w_A\cdot\vb\geq-h/(2d)$ and hence $w_A\cdot\va\geq h/2$ throughout the interval. We may integrate the active force directly. Its paired norm is bounded by
\be
 4e^{-h}\exp\big(s(2\|w_A\cdot\va\|_{\dot{G}^\infty_{s,R|K}})^{1/s}\big)
 \|C_A\|_{K,\eta}^2(1+2\eta\|w_A\cdot\va'\|_K)
\ee
by the relative exponential estimate and the product rule. Otherwise we have
\be
 \|1/(w_A\cdot\vb(t_b))\|_{L^\infty(\Mcal_t)}
 \leq\frac{4d}{h}\exp\big(2\sqrt n\,C_{\rm in}r(t)/R_b\big).
\ee
In this second case the estimate for the inverse uses no information about the exit. We use this bound in the two entrance tests for~\eqref{eq:mu-relative-bound}, restricting all norms to $\Mcal_t$. In particular the spatial oscillation costs a bounded factor whenever $r(t)/R_b$ stays bounded. The argument applies to either type of wall and uses only the elapsed duration. At $d=0$ we use the entrance data themselves.

\section{Global pointwise estimates across Kasner epochs and~bounces}
\label{sec:linearized-return-maps}

\subsection{Squeezing and the first derivatives of the velocity}
\label{subsec:global-velocity-squeezing}

\paragraph{Reference interval.}
We combine the local bounds of~\autoref{sec:pointwise-estimates} at fixed times. By~\autoref{prop:rolling-transverse-velocity} and~\autoref{cor:free-velocity-derivatives} below, the transverse component of a velocity derivative stays bounded and the longitudinal component grows at most linearly in the number of reflections. In~\autoref{thm:rolling-gevrey-velocity} below we estimate all orders together. We then transport the position and velocity errors by the ordered product of reflections and estimate the changes in the shear, torsion and frame.

We work in the billiard gauge on $[t_0,t]$, $t_0\geq3$, along a normal flow line or on the ball $\Mcal_t$ common to the preceding slices. We assume $3\leq n\leq9$, the fundamental rolling conditions~\eqref{std-rolling-fun}, future timelike initial position and the squeezing hypotheses of~\autoref{prop:basic-bounds-integrable}. We fix $V\in\Chamberred(w)$ with $\Vtot=1$. The positive quantity $d=G(-V,\vb)$ is nonincreasing by the differential squeezing estimate~\eqref{bound-NGVb-corr} {and satisfies $(1-1/\sqrt2)\vbtot\leq d\leq(1+1/\sqrt2)\vbtot$ by Step~{\bf 1} of the proof of~\autoref{prop:basic-bounds-lower-velocity-rolling}. This comparison uses the fixed timelike vector $V$ and holds even at a turning point where the normal velocity $w_A\cdot\vb$ vanishes.} We write $\rho^2=-G(\va,\va)$ and $Y=-G(\va,\vb)=\rho\del_t\rho$.

When $(1+|\va|)\Phi_{2,\mathrm{rel}}$ is bounded independently of $t$, we apply~\autoref{lem:global-ridge-squeezing} with the normalized direction $V_0=V$. This gives $Y\lesssim1$ and $\rho^2\lesssim2+t$ by~\eqref{eq:rolling-shifted-monotonicity}, together with the position and velocity bounds~\eqref{eq:squeezing-global-ridge}.

\paragraph{Fixed times and the Hamiltonian constraint.}
We compare the velocities at the entrance and exit of a complete bounce, where all wall potentials are small. We call a time \emph{free} if it belongs to the closure of a Kasner epoch. For the comparison we select the initial time, every entrance and exit reached by the solution, and the observation time $t$ when it is free. We list these times without repetition as $t_0=v_0<\cdots<v_m\leq t$. Inserting another free time merely restricts the estimate to a shorter interval. We keep the selected times and wall labels fixed under spatial differentiation and linearization.

We take $R_j=R_A$ on a complete bounce with $w_A\cdot\vb(v_{j-1})<0$ throughout the spatial ball $\Mcal_t$, and $R_j=\Id$ otherwise. Here $R_A X=X-(w_A\cdot X)w_A$. We write $q_j$ for the number of reflections up to $v_j$, with $q_0=0$. If $t$ lies inside a bounce, $v_m$ is its entrance and we apply~\autoref{prop:linear-bounce-comparison} on $[v_m,t]$.

At a free time the differentiated Hamiltonian constraint controls $G(\vb,X)$ for the two choices
\bel{eq:velocity-derivatives-X}
 X=\ehat_l(\vb)\quad(1\leq l\leq n)
 \qquad\text{or}\qquad X=\vb'.
\ee
This singles out a useful decomposition. With $\vb_j=\vb(v_j)$ and $d_j=G(-V,\vb_j)$, for a sequence $X=(X_j)_{0\leq j\leq m}$ {we use a vector $X_j^\perp$ in $V^\perp$ and a scalar $X_j^\parallel$ multiplying $\vb_j/d_j$. We denote the error in transport from $v_{j-1}$ to $v_j$ by $\Delta_j X$ and write}
\bel{eq:rolling-velocity-split}
 {X_j=X_j^\perp+\frac{X_j^\parallel}{d_j}\vb_j,\qquad X_j^\parallel=G(-V,X_j),\qquad X_j^\perp\in V^\perp,\qquad}
 \Delta_j X=X_j-R_jX_{j-1}\quad(j\geq1).
\ee
We measure the two components and the accumulated errors by
\be
 {M(X)=\max_j\Bigl(|X_j^\perp|+\frac{|X_j^\parallel|}{1+q_j}\Bigr),\qquad}
 E(X)=|X_0|+\sum_{j=1}^m(1+q_j)|\Delta_j X|.
\ee

For $X_j=\vb'(v_j)$ we insert the error of each passage as soon as it occurs. The longitudinal component is multiplied by a number in $(0,1]$, while the change in the Lorentzian square involves only the current error and the current variation. Thus the cost charged at $v_j$ is $(1+q_j)|\Delta_j X|$. The final factor $1+q_m$ converts the resulting estimate to the Euclidean norm. We use the same argument for each spatial derivative, retaining the differentiated constraint.

\begin{proposition}[Transverse and longitudinal components of velocity variations across reflections]\label{prop:rolling-transverse-velocity}
For the fixed times and incoming reflections above one has
\bel{eq:rolling-transverse-velocity}
 \max_j\frac{|X_j|}{1+q_j}\lesssim_n M(X)
 \lesssim_n E(X)+\max_j\frac{1+q_j}{d_j}|G(\vb_j,X_j)|.
\ee
For any two sequences $X,Z$ with the same $R_j$ one also has
\bel{eq:rolling-mixed-pairing}
 \max_j |G(X_j,Z_j)|\lesssim_n E(X)E(Z)+E(X)M(Z)+M(X)E(Z).
\ee
\end{proposition}

We use the mixed estimate when derivatives fall on both factors in $G(\vb,\vb)$. For null $\vb$, $G(\vb,X)=0$ and zero errors, the first estimate gives the linear growth bound of~\autoref{prop:solid-linearized-projection} below.

\begin{proof}
\noindent{\bf 1.} \emph{The longitudinal component.}
Since $|\vb_j|\lesssim_n d_j$, the decomposition gives the first inequality in~\eqref{eq:rolling-transverse-velocity}. On a reflected passage we have
\be
 {X_j^\parallel=\frac{G(-V,R_j\vb_{j-1})}{d_{j-1}}X_{j-1}^\parallel}
 {+(w_A\cdot V)(w_A\cdot X_{j-1}^\perp)+G(-V,\Delta_j X).}
\ee
{The multiplier is positive by future causality and equals $1+(w_A\cdot V)(w_A\cdot\vb_{j-1})/d_{j-1}<1$. On a direct passage it is one and the middle term vanishes. Thus $|X_j^\parallel|\lesssim_n E(X)+q_j\max_{i\leq j}|X_i^\perp|$.}

\bse
\vskip.2cm
\noindent{\bf 2.} \emph{The transverse component.}
Since $R_j$ preserves $G$, we have
\be
 G(X_j,Z_j)-G(X_{j-1},Z_{j-1})
 =G(\Delta_j X,Z_j)+G(X_j,\Delta_j Z)-G(\Delta_j X,\Delta_j Z).
\ee
We sum using $|Z_j|\lesssim_n(1+q_j)M(Z)$ and the analogous bound for $X_j$, which gives~\eqref{eq:rolling-mixed-pairing}. On $V^\perp$ the form $G$ is uniformly positive definite. Using $G(\vb_j,\vb_j)\leq0$, we find
\be
 {|X_j^\perp|^2\lesssim_n G(X_j^\perp,X_j^\perp)}
 {\leq G(X_j,X_j)-2\frac{X_j^\parallel}{d_j}G(\vb_j,X_j).}
\ee
The result follows by solving the quadratic inequality obtained from~\eqref{eq:rolling-mixed-pairing} with $Z=X$ and Step~1, namely
\be
 M(X)^2\lesssim_n E(X)^2+M(X)\Big(E(X)+\max_j\frac{1+q_j}{d_j}|G(\vb_j,X_j)|\Big).\qedhere
\ee
\ese
\end{proof}

\paragraph{Spatial derivatives and first variations.}
We first bound the duration of a Kasner epoch and the next bounce together. This controls the cost of division by the normal speeds at the two ends of the bounce.

\begin{corollary}[Spatial derivatives and first variations of the velocity at free times]\label{cor:free-velocity-derivatives}
Assume both sets of hypotheses of~\autoref{lem:global-ridge-squeezing}, the initial Kasner condition~\eqref{eq:initial-kasner-cut}, wall separation and spatial fluctuation as in~\autoref{prop:linear-depth}, and $\hsub(v)\gtrsim (2+v)^\delta$ on the interval for some $0<\delta<1/2$. Suppose the reference bounds through differential order two, including $\Phi_{2,0}$ and $e^{\hstop}$, grow at most polynomially in $2+v$. For $X=\vb'$ take a solution of the linearized Einstein equations and constraints with $\mathcal V_2$ polynomially bounded. For $X=\ehat_l(\vb)$ assume polynomial bounds on one further fixed spatial derivative of the reference factors. At any free time $v$ one has
\be
 \Bigl|X-\frac{G(-V,X)}{G(-V,\vb)}\vb\Bigr|\lesssim 1,\qquad
 |X|\lesssim \qnum(v).
\ee
The constants are independent of the endpoint for fixed polynomial bounds and a positive lower bound on the initial total speed.
\end{corollary}
\phantomsection\label{rates:use:12007}

\begin{proof}
\noindent{\bf 1.} \emph{Duration of a Kasner epoch and a bounce.}
By~\autoref{lem:linearized-wall-remainder} and the evolution equations for the active coefficients in~\autoref{prop:linear-gravity-protected} and~\autoref{prop:linear-symmetry-protected}, the discarded forces, $\del_t C_A$ for the active wall and their indicated derivatives are $\Obig(\exp(-c(2+v)^\delta))$. For a spatial derivative we differentiate the bracket products once, keeping their exponential factors.

We use Step~{\bf 1} of~\autoref{prop:finite-passage} without the square-root bound on the ridge thickness. Let $t_{\rm in}$ be any sufficiently late time in a Kasner epoch. Up to the end of the next bounce against $A$, we pair $\vb$ with the future timelike vector $V+R_AV$. It is orthogonal to $w_A$, so only discarded forces enter the derivative of this pairing, even on the bounce. Its magnitude is comparable to $\vbtot$. The integrated error from $t_{\rm in}$ onwards is $o((2+t_{\rm in})^{-1})$, whereas $\vbtot(t_{\rm in})\gtrsim(2+t_{\rm in})^{-1}$ by~\autoref{prop:basic-bounds-lower-velocity-rolling}. By~\eqref{eq:squeezing-global-ridge} and compression we obtain
\bel{eq:rolling-duration-from-squeezing}
 \vbtot(v)\asymp\vbtot(t_{\rm in}),\qquad
 (2+v)^\delta\lesssim\hsub(v)\lesssim\frac1{\vbtot(t_{\rm in})}\lesssim 2+t_{\rm in} .
\ee
On a Kasner epoch alone we may use $V$. Thus no Kasner epoch can last forever. The comparison also starts within a bounce and holds up to any observation time before exit.

\vskip.2cm
\noindent{\bf 2.} \emph{Summability.}
Write $X=D\vb$ for either derivative. On a late complete passage the smallness conditions for the normal dynamics~\eqref{eq:normal-passage-test} follow from the duration bound, the entrance height and the decay of the discarded forces. Indeed, $d=t_e-t_i$ is at most polynomial in $2+t_i$, so $\hsub(t_e)/(48d)$ is bounded below by an inverse power. Both left-hand sides decay faster than any inverse power since $w_A\cdot\va(t_i)\geq\hsub(t_i)/4$ and $C_A$ is polynomially bounded. Thus both inverse end speeds are polynomially bounded by~\autoref{prop:linear-depth}. For negative entrance speed, projection onto $w_A^\perp$ leaves only the discarded force. With $\mathfrak r=w_A\cdot\del_t\vb-4C_A^2W_A$, we obtain
\be
 \del_t\big((w_A\cdot\vb)^2+4C_A^2W_A\big)=2(w_A\cdot\vb)\mathfrak r+8C_AW_A\del_t C_A .
\ee
We integrate, divide the difference of the endpoint squares by $w_A\cdot(\vb(t_e)-\vb(t_i))$ and apply $D$ at fixed times. Both endpoint potentials and their derivatives are exponentially small. This gives $|\Delta_j X|\lesssim\exp(-c'(2+t_i)^\delta)$, as in~\autoref{prop:linear-normal-reflection}. For positive entrance speed the height stays at least as large as at entry, so direct integration gives the same estimate. On Kasner intervals we integrate the differentiated force. At a free time $2G(\vb,X)=D(G(\vb,\vb))$ is exponentially small. Indeed, differentiating the Hamiltonian constraint as after~\eqref{linear-billiard-all} keeps a bracket in every potential term, including the subdominant terms of~\autoref{lem:squeezing-acceptable}. Finally $d^{-1}\lesssim 2+v$, and complete passages have a positive minimum duration by their height gap and the speed bound. Thus $\qnum(v)\lesssim 1+v$. The entrance times are uniformly separated, so the weighted errors on complete passages are summable. On the disjoint Kasner intervals their sum is bounded by the integral of $C(1+v)\exp(-c(2+v)^\delta)$. On the fixed initial interval we bound the finitely many differences directly by the bounds on $X$ and the finitely many reflection matrices, without dividing by the incoming speed. We apply~\eqref{eq:rolling-transverse-velocity} with any free observation time as the last selected time.
\end{proof}

\subsection{Velocity derivatives in truncated Gevrey norms}
\label{subsec:global-velocity-gevrey}
\paragraph{The differentiated constraint.}
We use the same radius on $\Mcal_t$ for $X=\ehat_l(\vb)$ and for $X=\vb'$. To estimate a velocity derivative at the free times we need its initial value, its transport defects $\Delta_j X$ and the differentiated Hamiltonian constraint. For each ordered multi-index $I$ we apply~\eqref{eq:rolling-velocity-split} to $X_I=(\ehat_I X(v_j))_j$. In the constraint we differentiate the \emph{scalar} $G(\vb,X)$ before estimating any products. We collect these three contributions in
\be
\aligned
 A_I(X)&=E(X_I)+\max_j\frac{1+q_j}{d_j}\big|\ehat_I G(\vb,X)(v_j)\big|,\\
 \mathcal A_k(X)&=\frac{R^k}{(k!)^s}\Big(\sum_{|I|=k}\|A_I(X)\|_\infty^2\Big)^{1/2},
 \qquad \mathcal A(X)=\sum_{k=0}^K\mathcal A_k(X).
\endaligned
\ee
We define $\mathcal M_k(X),\mathcal M(X)$ in the same way using $M(X_I)$. In particular $\Delta_j X_I=\ehat_I(\Delta_j X)$, since the selected times and walls are fixed. By~\eqref{eq:rolling-velocity-comparison} and $q_j\leq\qnum(t)$ we have $\max_j\|(1+q_j)/d_j\|_\infty\lesssim t\qnum(t)$ for a positive initial lower bound. For $t\geq2$, the sharper comparison below uses $d_j\asymp_n\vbtot(v_j)$ and $\inf_j\del_t\hcomp(v_j)\gtrsim\hcomp(t)/(2+t)$, since $\vbtot(v_j)\geq\del_t\hcomp(v_j)$. Both standard triples satisfy this derivative bound by~\autoref{lem:standard-rolling-triples}, since $\hcomp(u)/(2+u)$ decreases. For $\deltab t\geq8n^2$, the ridge bound in~\eqref{eq:basic-rate-bounds} gives $\deltab t/\fsub(\deltab t)\geq1$. {The maximum below involves the inverse timelike pairings $1/d_j$, independently of the incidence angles. We call it the} \niceword{weighted inverse speed}. With constants also depending on the comparison for $\del_t\hcomp$, we obtain
\bel{eq:rolling-derivative-factor}
 \Lambda\coloneqq\max_j\Bigl\|\frac{1+q_j}{d_j}\Bigr\|_\infty
 \lesssim\frac{t}{\hcomp(t)}\qnum(t)\lesssim_n\hder(t).
\ee

We measure the initial values, transport defects and constraint terms for the spatial derivatives of the reference velocity by
\bse
\be
 \mathcal A(\ehat\vb)\coloneqq\max_{1\leq l\leq n}\mathcal A(\ehat_l(\vb)).
\ee
Indeed, when a nonempty group of derivatives falls on the first factor of $G(\vb,X)$, the last derivative in this group acts on $\vb$. This accounts for the spatial input $\mathcal A(\ehat\vb)$ even when $X=\vb'$. For these rates and $t\geq 2$, by~\eqref{eq:rolling-derivative-factor}, for $R\leq R_0/\hder(t)$ we have
\be
 R\Lambda\lesssim_n R_0\,
 \frac{\qnum(t)}{\deltab t/\fsub(\deltab t)+\qnum(t)}\lesssim_n R_0 .
\ee
\ese
\Needspace{4\baselineskip}
\begin{theorem}[Truncated Gevrey bounds for derivatives of the velocity at fixed times]\label{thm:rolling-gevrey-velocity}
On a pointed rolling development in the billiard gauge satisfying the rolling conditions~\eqref{std-rolling-fun} and the squeezing hypotheses of~\autoref{prop:basic-bounds-integrable}, take the fixed times and reflections of~\autoref{prop:rolling-transverse-velocity} on $\Mcal_t$. For the reference velocity $\vb$ and its linearization $\vb'$, with $s>1$, $R>0$ and $K\in\mathbb N\cup\{0\}$, one has for $X=\ehat_l(\vb)$ or $X=\vb'$
\bse
\bel{eq:rolling-gevrey-velocity}
 \max_j\frac{\|X(v_j)\|_{G^\infty_{s,R|K}}}{1+q_j}
 \lesssim_n\mathcal M(X)
 \leq C\mathcal A(X)\sum_{\nu=0}^K
 \frac{1}{(\nu!)^{s-1}}\,(CR\Lambda\mathcal A(\ehat\vb))^\nu,
\ee
where $C$ depends only on $n$. If $R\Lambda\mathcal A(\ehat\vb)\leq B$, one has
\be
 \max_j\frac{\|\vb'(v_j)\|_{G^\infty_{s,R|K}}}{1+q_j}
 \leq C(n,s,B)\,\mathcal A(\vb')
\ee
\ese
uniformly in $K$ and in the number of bounces.
\end{theorem}
\phantomsection\label{rates:use:12078}

Thus the variation enters linearly. We bound both $\mathcal A(\vb')$ and $\mathcal A(\ehat\vb)$ by summing the local errors and the constraint terms with the initial contribution in~\eqref{eq:velocity-input-sum} below. For the reference solution we take $K=\Kmax(t)-1$. Removing the last index of each nonempty multi-index and using $R^{k+1}/((k+1)!)^s\leq R\,R^k/(k!)^s$, we obtain
\be
 \|\vb(v_j)\|_{\dot{G}^\infty_{s,R|\Kmax(t)}}\lesssim_n R(1+q_j)\max_l\mathcal M(\ehat_l(\vb)).
\ee

\begin{proof}
\bse
\noindent{\bf 1.} \emph{Mixed products.}
At each selected time and for $|I|=k$ the product rule gives
\be
 G(\vb,\ehat_I X)=\ehat_I G(\vb,X)-
 \sum_{\emptyset\ne J\subset I}G(\ehat_J\vb,\ehat_{I\setminus J}X),
\ee
where we select positions and preserve their order. For $|J|=j$ the last index of $J$ gives one of the $\ehat_l(\vb)$. We apply~\eqref{eq:rolling-mixed-pairing} to each pair of sequences. For fixed positions the square sum over multi-indices factors into the two square sums, with a factor at most $\sqrt n$ for the last index. The weight including the choices of positions is
\bel{eq:rolling-gevrey-shift}
 \binom{k}{j}\frac{R^k}{(k!)^s}\frac{((j-1)!)^s((k-j)!)^s}{R^{k-1}}
 =\frac{R}{j^s}\binom{k}{j}^{1-s}\leq R k^{1-s},
\ee
since $j\binom{k}{j}\geq k$. Put $L_k=\mathcal A_k+\mathcal M_k$ and, as above, write $\mathcal A_k(\ehat\vb)$ and $L_k(\ehat\vb)$ for the respective maxima over the $n$ derivatives $\ehat_l(\vb)$. By~\eqref{eq:rolling-transverse-velocity} we obtain for $k\geq1$
\be
 L_k(X)\leq C\mathcal A_k(X)+CR\Lambda k^{1-s}
 \sum_{p+q=k-1}\big(\mathcal A_{p}(\ehat\vb)L_q(X)+L_{p}(\ehat\vb)\mathcal A_q(X)\big).
\ee
Each product contains an input factor by~\eqref{eq:rolling-mixed-pairing}.
\ese

\vskip.2cm
\noindent{\bf 2.} \emph{Summation over the orders.}
Each substitution lowers the total order by one. More precisely, we have
\be
 L_k(X)\leq C\sum_{\nu=0}^k\frac{1}{(\nu!)^{s-1}}\,(CR\Lambda)^\nu
 \sum_{j_0+\cdots+j_\nu=k-\nu}\mathcal A_{j_0}(X)
 \prod_{a=1}^\nu\mathcal A_{j_a}(\ehat\vb) .
\ee
Indeed $L_0(X)\leq C\mathcal A_0(X)$. At each step we expand the one remaining $L$ factor. Either we set aside a spatial input and continue with $X$, or we set aside the input for $X$ and continue with a spatial derivative. Thus every term has exactly one input for $X$ and $\nu$ spatial inputs, with at most $2^\nu$ choices absorbed in $C^\nu$. The $\nu$ positive orders to which we apply the recurrence decrease strictly, so their product is at least $\nu!$.

When we sum over $k\leq K$, the input orders still satisfy $j_0+\cdots+j_\nu\leq K-\nu$. Only now do we drop this restriction and bound the convolution by $\mathcal A(X)(n\mathcal A(\ehat\vb))^\nu$, since $\sum_{j=0}^K\mathcal A_{j}(\ehat\vb)\leq n\mathcal A(\ehat\vb)$. This proves~\eqref{eq:rolling-gevrey-velocity}. The ratio of consecutive terms in its majorant series is $CR\Lambda\mathcal A(\ehat\vb)/(\nu+1)^{s-1}$. For fixed $s>1$, a uniform bound on $R\Lambda\mathcal A(\ehat\vb)$ therefore suffices, without any smallness condition. By~\eqref{eq:rolling-derivative-factor}, for either standard triple it suffices that $R\leq R_0/\hder(t)$ and $\mathcal A(\ehat\vb)$ be bounded, with $R_0$ fixed. In particular $\mathcal A(\ehat\vb)$ includes the spatial derivatives of the initial velocity. For the rates~\eqref{eq:rates-ridge}, when the count~\eqref{eq:weighted-entrances} below applies, we even have $R\Lambda\lesssim R_0(2+t)^{-1/3}$ for fixed $\deltab$ and $R\leq R_0/\hder(t)$.
When $\mathcal A(\ehat\vb)$ is bounded, $R_\infty\hder\lesssim1$ suffices by~\eqref{eq:rolling-derivative-factor}.
\phantomsection\label{rates:use:12118}
\end{proof}

\paragraph{Summation of the local errors.}
We select only the initial time, the endpoints of complete bounces and the final free time, omitting repetitions. With $\|\cdot\|_K=\|\cdot\|_{G^\infty_{s,R|K}}$ on $\Mcal_t$, the triangle inequality for the square sum over multi-indices gives
\bel{eq:velocity-input-sum}
 \mathcal A(X)\lesssim_n\|X(t_0)\|_K+\sum_{j=1}^m(1+q_j)\|X(v_j)-R_jX(v_{j-1})\|_K +\sum_{j=0}^m(1+q_j)\|d_j^{-1}\|_\infty\,\|G(\vb,X)(v_j)\|_K .
\ee
Only the scalar $2G(\vb,X)=D(G(\vb,\vb))$ is differentiated in the last sum, where $D$ denotes $\ehat_l$ or the first variation. The factor $d_j^{-1}$ is evaluated after differentiation.

For example, let $H$ be nonnegative and nonincreasing with $\int_{t_0}^\infty(2+v)^2H(v)\,dv<\infty$. Suppose the scalar norm at a selected time and the norm of the velocity error on a complete bounce are bounded by $H$ at the selected time and at entry, respectively, and the error on a Kasner interval by the integral of $H$ over that interval. Both sums are then bounded uniformly in the final time and in $K$ whenever these bounds are uniform. Indeed, $1+q_j$ and $\|d_j^{-1}\|_\infty$ are $\Obig(2+v_j)$, the entrance times are uniformly separated, as are the exit times, and the Kasner intervals are disjoint.

For each fixed $K$, the polynomial bounds of~\autoref{cor:free-velocity-derivatives} extended by $K$ spatial derivatives give $H(v)=C_K\exp(-c_K(2+v)^\delta)$ at $R=R_0/\hder(t)$. In the proof of that corollary, each differentiated error keeps an exponentially small factor. Derivatives of the inverse of $w_A\cdot(\vb(t_e)-\vb(t_i))$ cost only polynomial factors on late reflected passages by~\autoref{prop:linear-depth}. The differentiated Hamiltonian constraint gives the same decay at free times. The constants in these fixed-order bounds may depend on $K$.

For a growing cutoff we estimate the entire sum before using the decay. For instance, consider a discarded term $e^\varphi\pi$ with $\sup\varphi\leq-\delta\hsub(v)$ at time $v$ for some $\delta>0$. By the product rule and the relative exponential estimate~\eqref{eq:relative-gevrey-exponential-summed}, at the same radius and for every $K$ we have
\be
 \|e^\varphi\pi\|_K
 \leq\|\pi\|_K e^{-\delta\hsub(v)}
       \sum_{j=0}^K\frac{1}{(j!)^s}\,\|\varphi\|_{\dot{G}^\infty_{s,R|K}}^j
 \leq\|\pi\|_K\exp\!\big(-\delta\hsub(v)+s\|\varphi\|_{\dot{G}^\infty_{s,R|K}}^{1/s}\big).
\ee
Here the seminorm of $\varphi$ starts at order one. For a spatial derivative or a variation $D$, the same estimate applies with $\pi$ replaced by $D\pi+\pi D\varphi$. Thus, if these prefactors have polynomial bounds uniform in $K$ and $s\|\varphi\|_{\dot{G}^\infty_{s,R|K}}^{1/s}\leq(\delta-\delta')\hsub(v)$ for some $0<\delta'<\delta$, the differentiated term retains the decay $e^{-\delta'\hsub(v)}$ up to a polynomial. Under the lower power bound on $\hsub$ this suffices for summation. We verify this estimate for spatial derivatives in Step~3 of~\autoref{prop:velocity-input} below under the bootstrap bounds at the chosen radius. The variation requires its own bounds on the differentiated prefactors.

\paragraph{Relative normal velocity.}
At a selected time $v_j$ where $w_A\cdot\vb(v_j)$ is bounded away from zero, the decomposition gives
\be
 {\frac{w_A\cdot X_j}{w_A\cdot\vb(v_j)}=\frac{w_A\cdot X_j^\perp}{w_A\cdot\vb(v_j)}+\frac{X_j^\parallel}{d_j}.}
\ee
Thus only the transverse component costs an inverse normal speed. Put $L=\|1/(w_A\cdot\vb(v_j))\|_\infty+\Lambda$ and $\mathcal M(\ehat\vb)=\max_l\mathcal M(\ehat_l(\vb))$. We obtain
\bel{eq:rolling-relative-velocity}
 \Bigl\|\frac{w_A\cdot X(v_j)}{w_A\cdot\vb(v_j)}\Bigr\|_{G^\infty_{s,R|K}}
 \leq C L\mathcal M(X)\sum_{\nu=0}^K\frac{1}{(\nu!)^{s-1}}\,(CRL\mathcal M(\ehat\vb))^\nu .
\ee
Indeed, we differentiate $(w_A\cdot\vb(v_j))\,\frac{w_A\cdot X_j}{w_A\cdot\vb(v_j)}=w_A\cdot X_j$. After division by $w_A\cdot\vb(v_j)$, the term with all derivatives on $X$ is bounded at order $k$ by $C L\mathcal M_k(X)$. For the terms with $j'\geq1$ derivatives on $w_A\cdot\vb(v_j)$ the same decomposition and~\eqref{eq:rolling-gevrey-shift} give $CRL k^{1-s}\mathcal M_{j'-1}(\ehat\vb)$ times the norm of order $k-j'$ of the quotient. The same iteration gives~\eqref{eq:rolling-relative-velocity}.

\paragraph{The incoming speed and the duration of the preceding epoch.}
Let $t_{2q}$ start the Kasner epoch preceding a complete bounce $[t_i,t_e]$ against $A$. Write $\delta$ for the lower growth exponent of $\hsub$ in~\autoref{cor:free-velocity-derivatives}. Under the reference hypotheses of~\autoref{cor:free-velocity-derivatives}, for all sufficiently late $t_{2q}$ we have

\bel{eq:normal-velocity-on-initial-ball}
 \inf_{\Mcal_{t_{2q}}}|w_A\cdot\vb(t_{2q})|\geq
 \frac{\hsub(t_e)}{12(t_e-t_i)}-C\exp(-c(2+t_{2q})^\delta).
\ee
Indeed, the first term bounds the entrance speed from below on the reference line labelled $x_*$ by~\autoref{prop:linear-depth}. Integrating the Kasner force back to $t_{2q}$ costs at most the integral of its decreasing majorant to infinity. On the entire ball $\Mcal_{t_{2q}}$ the oscillation at $t_{2q}$ is bounded by $Cr(t_{2q})\max_l\|\ehat_l(\vb)(t_{2q})\|_\infty$ along radial geodesics. This has the same exponential bound by the prescribed spatial radius~\eqref{mathringR-3-value} and the polynomial derivative bounds. At entry, the identity~\eqref{mu-tau-params} gives $\mu_\diamond\geq |w_A\cdot\vb(t_i)|$ pointwise. Thus the same lower bound holds for $\inf_{\Mcal_{t_i}}\mu_\diamond$, up to the exponentially small errors just estimated. Compression alone controls only the total velocity.

Thus $\|1/(w_A\cdot\vb(t_{2q}))\|_\infty\lesssim\hder(t_{2q})$ if $(t_e-t_i)/\hsub(t_e)\lesssim\hder(t_{2q})$, since $\hder(t_{2q})$ grows at most polynomially. We first give a sufficient condition using only the total speed at $t_{2q}$. Indeed, if $\fsub(y)\gtrsim y^\alpha$ for large $y$ and some $\alpha>0$, then~\eqref{eq:rolling-duration-from-squeezing} and~\eqref{eq:squeezing-global-ridge} give $(t_e-t_{2q})\vbtot(t_{2q})\lesssim\vatot(t_e)\lesssim\vbtot(t_{2q})^{-1/\alpha}$ on the reference line. Hence
\be
 \frac{t_e-t_i}{\hsub(t_e)}\lesssim (t_e-t_{2q})^{1-\delta}
 \lesssim \vbtot(t_{2q})^{-(1+1/\alpha)(1-\delta)}.
\ee
For the rates~\eqref{eq:rates-ridge}, we can take $\alpha=1/2$ and $\delta=1/6$. Compression alone then gives an upper bound of order ${t_{2q}}^{5/3}$ in this calculation, whereas the first summand in $\hder(t_{2q})$ has order ${t_{2q}}^{7/6}$. The following comparison uses the separation from the other walls to recover the latter scale.
Whenever the duration test holds,~\eqref{eq:rolling-relative-velocity} for the history ending at $t_{2q}$ gives~\eqref{eq:incoming-log-speed} and~\eqref{eq:incoming-linear-speed} at $R_0/\hder(t_{2q})$ for bounded inputs, with the variation normalized as there.

Before exit, if $w_A\cdot\va$ decreases on average, we can replace the first term in~\eqref{eq:normal-velocity-on-initial-ball} by $w_A\cdot(\va(t_i)-\va(v))/(v-t_i)$. Indeed $w_A\cdot\del_t^2\va\geq-|\mathfrak r|$ with exponentially small integrated remainder. These tests give sufficient criteria for the relative normal velocity conditions~\eqref{eq:incoming-log-speed} and~\eqref{eq:incoming-linear-speed} when the corresponding inputs in~\eqref{eq:velocity-input-sum} are bounded and the resulting lower bound is at least $c/\hder(t_{2q})$.

\paragraph{A lower bound for the entrance speed from a later wall height.}
Under the hypotheses of~\autoref{prop:finite-passage}, suppose that after the entrance $t_i$ the reference trajectory reaches
\bse
\be
 w_A\cdot\va(s)=\fsub(\vatot(s))
\ee
at some time $s$ in the development. We take the first such time. In particular, it exists if a later entrance at a different wall has already occurred, by ridge separation. For all sufficiently late $t_{2q}$ we claim that
\be
 \inf_{\Mcal_{t_{2q}}}|w_A\cdot\vb(t_{2q})|\gtrsim\frac{\vbtot(t_{2q},x_*)}{\sqrt t_{2q}}
 \geq\frac{\del_t\hcomp(t_{2q})}{\sqrt t_{2q}} .
\ee
\ese
For the rates~\eqref{eq:rates-ridge} the last quantity controls $1/\hder(t_{2q})$ up to a constant. This argument uses only the history up to $s$. For the rates~\eqref{eq:rates-ridge}, in the case $w_A\cdot\va(t_{2q})<2w_A\cdot\va(t_i)$ of~\autoref{prop:moving-entrance}, it suffices to reach the lower, fixed level $\fsub(\vatot(t_i))$. Indeed, $\vatot(t_i)\lesssim t_{2q}$ by~\eqref{eq:finite-passage} and~\eqref{eq:squeezing-global-ridge}, so~\eqref{eq:entry-ridge-time} gives the same bound on the reference line. We transfer it to $\Mcal_{t_{2q}}$ as above.

\noindent{\bf 1.} \emph{One wall up to the comparison time.}
Work on the reference line labelled $x_*$ and put $v=\vbtot(t_{2q})$ and $u=w_A\cdot\vb(t_{2q})$. Until $t_i$ all heights are at least $\hsub/3$. From $t_i$ to $s$ all other heights are at least $\fsub(\vatot)$, even if the decomposition records several passages at $A$. Step~1 of~\autoref{prop:finite-passage} therefore gives $\vbtot\asymp v$ and a polynomial bound on $s$ in terms of $t_{2q}$. The tangential velocity is constant up to rapidly decreasing errors. By the Hamiltonian constraint as in Step~2 there, $|w_A\cdot\vb|\leq |u|+\Obig_m({t_{2q}}^{-m})$ for every fixed $m$, since the potential at $t_{2q}$ is rapidly decreasing. Writing $H=v(s-t_{2q})$, we deduce
\be
 \sqrt H\lesssim\fsub(\vatot(s))\lesssim w_A\cdot(\va(s)-\va(t_i))
 \leq (s-t_{2q})(|u|+\Obig_m({t_{2q}}^{-m})).
\ee
Indeed $\vatot(s)\gtrsim H$ and the entrance height is at most $\fsub(\vatot(s))/3$.

\vskip.2cm
\noindent{\bf 2.} \emph{Use of the ridge inequality at an intermediate time.}
Put $M_{\rm in}=\max(\sqrt t_{2q},\vatot(t_{2q}))$ and $L=\min(H,M_{\rm in}v/|u|)$, with $L=H$ if $u=0$. We show $L\lesssim t_{2q}$. Suppose $L\geq t_{2q}$. Up to $t_{2q}+L/v$ the change in the height of $A$ is $\Obig(M_{\rm in})$. All other heights lie below their free affine extensions up to rapidly decreasing errors, since the mixed wall products are nonpositive. By nonnegativity at $t_{2q}+L/v$, every negative wall component of $\vb(t_{2q})/v$ has magnitude at most $CM_{\rm in}/L$.

We may now repeat the edge decomposition of Step~3 of~\autoref{prop:finite-passage} with $L$ in place of its displacement. Two distinct walls have both initial heights $\Obig(t_{2q}/M_{\rm in})$ and absolute normalized velocities $\Obig(M_{\rm in}/L)$. At $t_{2q}+\lambda L/v$, with $\lambda=t_{2q}/{M_{\rm in}}^2$, their heights are at most $C(t_{2q}/M_{\rm in}+\lambda M_{\rm in})$, including $A$ if selected, by Step~1. The ridge inequality gives $\sqrt{\lambda L}\lesssim t_{2q}/M_{\rm in}$, as required. If $L=H$, Step~1 gives $|u|\gtrsim v/\sqrt t_{2q}$. Otherwise $|u|\gtrsim M_{\rm in}v/t_{2q}$ gives the same conclusion. The spatial oscillation estimate used in~\eqref{eq:normal-velocity-on-initial-ball} transfers the bound to $\Mcal_{t_{2q}}$.

Consequently, for the rates~\eqref{eq:rates-ridge} the sum of the inverse normal speed and $\Lambda$ in the relative velocity estimate~\eqref{eq:rolling-relative-velocity} is $\Obig(\hder(t_{2q}))$ on these histories. The two relative velocity estimates still require control of the corresponding Gevrey inputs.

\subsection{Transport of position and velocity by successive reflections}
\label{subsec:linearized-successive-bounces}\label{subsec:linearized-reflection-products}\label{subsec:linearized-weighted-estimates}

\paragraph{The displacement at a bounce.}
On each reflected passage $[t_j^-,t_j^+]$ against $A_j$, $1\leq j\leq q$, we compare the incoming and outgoing affine extensions at a fixed time $s_j\in(t_j^-,t_j^+)$. Their differences after reflection are
\be
 r_{b,j}=\vb(t_j^+)-R_{A_j}\vb(t_j^-),\qquad r_{a,j}=\va(t_j^+)-R_{A_j}\big(\va(t_j^-)+(t_j^+-t_j^-)\vb(t_j^-)\big)-(t_j^+-s_j)r_{b,j}.
\ee
By~\autoref{prop:single-wall-endpoints}, $r_{a,j}$ contains $\log(|C_{A_j}|/\mu)w_{A_j}$ evaluated at entry. Its variation contributes $(C_{A_j}'/C_{A_j}-\mu'/\mu)w_{A_j}$. Changing $s_j$ costs at most the duration times the velocity error.

\begin{definition}\label{def:ordered-reflections}
For $v\leq t$, let $s_{j_1}<\cdots<s_{j_k}$ be all the reflection times in $(v,t]$. One defines the \niceword{ordered product of reflections} from $v$ to $t$ by
\be
 P(t,v)=R_{A_{j_k}}\cdots R_{A_{j_1}}\quad(k\geq1),\qquad
 P(t,v)=\Id\quad(k=0).
\ee
Thus the earliest reflection acts first, and $P(t,s)P(s,v)=P(t,v)$ for $v\leq s\leq t$.
\end{definition}

The product acts on vectors in the billiard space. In particular, $P(t,s_j)$ transports an error inserted just after the reflection at $s_j$ through all subsequent reflections up to $t$. We set $F=\del_t\vb$ off the reflected passages and $F=0$ on them. For an arbitrary vector $Z\in\mathbb R^n$ in the billiard space we use either its Euclidean norm or $|Z|_{p(v)}/\rho(v)$, where $p=\va^{\text{unit}}=\va/\rho$ on the reference line and $|Z|_p^2=G(Z,Z)+2G(Z,p)^2$. In the paired norm of~\autoref{sec:pointwise-estimates} we apply the chosen vector norm to each ordered derivative on the common ball. For the weighted norm the time axis and weight are common to the ball and applied after differentiation.

\Needspace{4\baselineskip}
\begin{proposition}[Accumulation of position and velocity errors across reflections]\label{prop:joined}\label{prop:linear-accumulated-positions}
For free times $\underline t\leq t$ enclosing $q$ reflected passages, the ordered product $P$ of~\autoref{def:ordered-reflections} acts on each entry. One has
\be
 \medmuskip=2mu \thickmuskip=3mu
 \begin{pmatrix}\vb(t)\\ \va(t)\end{pmatrix}
 =P(t,\underline t)\!\begin{pmatrix}\vb(\underline t)\\ \va(\underline t)+(t-\underline t)\vb(\underline t)\end{pmatrix}
 +\int_{\underline t}^t P(t,v)\!\begin{pmatrix}F(v)\\ (t-v)F(v)\end{pmatrix}\,dv
 +\sum_{j=1}^q P(t,s_j)\!\begin{pmatrix}r_{b,j}\\ r_{a,j}+(t-s_j)r_{b,j}\end{pmatrix}.
\ee
Let $C$ bound the operator norm of $P(t,v)$ from the norm at $v$ to that at $t$ for all $\underline t\leq v\leq t$. For any nonincreasing Gevrey radius, one has
\be
 \|\vb(t)\|_{K,\eta}+\frac{\|\va(t)\|_{K,\eta}}{1+t-\underline t}
 \leq 2C\biggl(\|\vb(\underline t)\|_{K,\eta}+\frac{\|\va(\underline t)\|_{K,\eta}}{1+t-\underline t}
 +\int_{\underline t}^t\|F(v)\|_{K,\eta}\,dv
 +\sum_{j=1}^q\Bigl(\|r_{b,j}\|_{K,\eta}+\frac{\|r_{a,j}\|_{K,\eta}}{1+t-\underline t}\Bigr)\biggr).
\ee
One uses the vector norm at $s_j$ and the Gevrey radius at $t_j^+$ for each defect. The same estimate holds for the linearization alone.
\end{proposition}
\begin{proof}
We replace each reflected passage by its two affine extensions. Multiplying by $P(v,\underline t)^{-1}$ unfolds the trajectory. The velocity and position then jump at $s_j$ by $P(s_j,\underline t)^{-1}r_{b,j}$ and $P(s_j,\underline t)^{-1}r_{a,j}$, respectively. We integrate twice and multiply by $P(t,\underline t)$. Ordered derivatives and variations commute with the fixed matrices and integrals. We apply the operator bound once to each term, using $t-v,t-s_j\leq t-\underline t$.
\end{proof}

\paragraph{Hyperbolic distances at the reflection times.}
We take $s_j$ at an interior minimum of the active height on the reference line and write $h_A(p)=\operatorname{arsinh}((w_A\cdot p)/\sqrt2)$ for the signed hyperbolic distance to wall $A$. To transport position errors and arbitrary sources we compare the endpoints of the unfolded path. The estimate for the differentiated velocities in~\autoref{thm:rolling-gevrey-velocity} is independent of this comparison.
For instance, taking $v=s_j$ and $Z=r_{b,j}$ in the next proposition bounds the effect of all subsequent reflections on the velocity error of a single passage. We compare the norms at the two ends of the unfolded path only once.
The exponent is twice the sum of the absolute hyperbolic distances at the minima. By~\autoref{cor:linear-radial-complete} below, this sum is bounded independently of the number of reflections under the stated growth and separation assumptions.

\begin{proposition}[Hyperbolic bound on the ordered product of reflections and count of bounces]\label{prop:linear-rolling-reflections}
Let $v\leq t$ be two times on the reference line labelled $x_*$ and $P(t,v)$ the ordered product of~\autoref{def:ordered-reflections} with $s_j$ chosen at the intervening minima. Under the causality hypotheses of~\autoref{prop:basic-bounds-timelike}, for every $Z\in\mathbb R^n$ one has
\bel{eq:rolling-whole-transport}
 \frac{|P(t,v)Z|_{p(t)}}{\rho(t)}
 \leq\exp\Big(2\sum_{v<s_j\leq t}|h_{A_j}(p(s_j))|\Big)\frac{|Z|_{p(v)}}{\rho(v)} .
\ee
On $R\leq\rho<eR$, suppose every pair of distinct heights has sum at least $2h$, with $0<h\leq R$. If consecutive reflected minima occur at distinct walls and have absolute heights at most $L\leq h/(4e)$, their number is at most $1+C_nR/h$ and the sum of their absolute hyperbolic distances to the walls is $\lesssim_n L/h$.
\end{proposition}
\begin{proof}
\bse
The path $s\mapsto P(s,v)^{-1}\va^{\text{unit}}(s)$ on $[v,t]$ has length at most $\log(\rho(t)/\rho(v))$ between jumps, summed over all continuous pieces, by the hyperbolic length bound~\eqref{eq:rolling-hyperbolic-length}. At $s_j$ we insert the geodesic between the two limits. Its length is $2|h_{A_j}|$ since $-G(p,R_Ap)=1+(w_A\cdot p)^2$. Along the geodesic joining the two endpoints of the unfolded path, parametrized by arclength, each fixed $Z\ne0$ satisfies
\be
 \bigl|\frac{d}{d\ell}\log|Z|_p\bigr|
 =\frac{2|G(Z,p)G(Z,\dot p)|}{|Z|_p^2}\leq1
\ee
by the orthogonal decomposition along $p$. Integration for the fixed vector $Z$ gives~\eqref{eq:rolling-whole-transport} by Lorentz invariance. Between consecutive minima the signed distance to the first wall increases by at least
\be
 \operatorname{arsinh}\frac{2h-L}{\sqrt2 eR}
 -\operatorname{arsinh}\frac{L}{\sqrt2 R}\gtrsim h/R .
\ee
The distance is $1$-Lipschitz and the original path has length at most one in the interval, which gives the count. Each minimum contributes at most $L/(\sqrt2 R)$ to the sum.
\ese
\end{proof}

\paragraph{Projection onto the next wall.}
We make the dependence on the initial slice explicit.

\begin{lemma}[Euclidean and wall-normal bounds for the product of reflections]\label{lem:euclidean-reflection-products}
Under the hypotheses of~\autoref{prop:linear-rolling-reflections} let $D$ bound the sum of the absolute hyperbolic distances at the minima. For $\underline t\leq\overline t$ and $s_j>\underline t$ one has
\bse
\bel{eq:euclidean-reflection-products}
 \|P(\overline t,\underline t)\|_{\rm op}
 \leq C e^{2D}\vatot(\overline t),
\ee
\bel{eq:normal-reflection-products}
 |w_{A_j}\cdot P(s_j^-,\underline t)Z|
 \leq C e^{2D}\rho(s_j)|Z|,
\ee
\ese
where $C=C_n|\va(t_0)|/\rho(t_0)^2$.
\end{lemma}
\begin{proof}
Decomposition along $p$ and $p^\perp$ compares $|\cdot|_p$ and the Euclidean norm in both directions with factor $C_n|p|$. Indeed, for $Z\perp_G p$, $Z_{\rm tot}p_{\rm tot}=Z\cdot p$ gives $|Z|^2\leq p_{\rm tot}^2 G(Z,Z)$ by Cauchy--Schwarz. Causality gives
\be
 \rho(v)^2\geq-G(\va(t_0),\va(v))
 \geq\frac{\rho(t_0)^2\vatot(v)}{\vatot(t_0)+|\va(t_0)|}.
\ee
Thus conversion at $\underline t$ in~\eqref{eq:rolling-whole-transport} costs at most $C$ after division by $\rho(\underline t)$. Conversion at $\overline t$ gives the first bound. Just before $s_j$ the sum of distances is at most $D-|h_{A_j}|$ and $|w_{A_j}|_{p(s_j)}^2=2\cosh(2h_{A_j})$. The second bound follows by Cauchy--Schwarz in the norm at $s_j$.
\end{proof}

\paragraph{Summation over radial intervals.}
We count each bounce at its minimum. The comparison between its entrance and exit radii follows from squeezing, even when the passage crosses several radial intervals.
\begin{corollary}[Summability of the hyperbolic distances to the reflecting walls]\label{cor:linear-radial-complete}
Assume the reference hypotheses of~\autoref{cor:free-velocity-derivatives} through differential order two, with $\rho\geq1$. Select all sufficiently late complete passages with negative entrance speed. For any $\sigma>0$ such that $\hsub\gtrsim\rho^\sigma$ one sets $h_R=c\min(R,R^\sigma)$ with $c>0$ sufficiently small. Then one has
\be
 \#\{j:R\leq\rho(s_j)<eR\}\lesssim 1+R/h_R,\qquad
 \sum_{R\leq\rho(s_j)<eR}|h_{A_j}(\va^{\text{unit}}(s_j))|\lesssim\frac{\log(2+R)}{h_R}.
\ee
One can take $\sigma=2\delta$. In particular $D$ in~\autoref{lem:euclidean-reflection-products} is bounded independently of the final time.
\end{corollary}
\phantomsection\label{rates:use:12316}

Since $|w_{A_j}|_{p(s_j)}\lesssim 1$, the logarithmic shifts in~\autoref{prop:linear-accumulated-positions} contribute to the weighted position variation at order zero at most
\be
 \frac{C}{h_R}\max_{R\leq\rho(s_j)<eR}
 \Bigl|\frac{C_{A_j}'}{C_{A_j}}-\frac{\mu'}{\mu}\Bigr|(t_j^-),
\ee
with empty maximum zero.

\begin{proof}
If $1+v\lesssim(1+\rho)^m$ and $\hsub\gtrsim\rho^\sigma$ as in~\autoref{subsec:stability-statement}, we may take $\delta=\sigma/m$. By the monotonicity and geometric bounds~\eqref{eq:rolling-shifted-monotonicity}--\eqref{eq:geometric-ridge-bounds} and~\eqref{std-rolling-fun} we have $(2+v)^\delta\lesssim\hsub(v)\lesssim\rho(v)\lesssim(2+v)^{1/2}$ at late times. For the middle inequality we use $\rho^2\gtrsim\vatot\hsub$ and $\hsub\leq\vatot$. The duration estimate~\eqref{eq:rolling-duration-from-squeezing} therefore gives $\rho(t_j^+)\lesssim\rho(t_j^-)^{1/(2\delta^2)}$. A passage with minimum in the given interval has polynomial duration in $R$ and entrance radius at least $c_1 R^{2\delta^2}$. Its inverse end speeds are polynomially bounded and its minimum height is $\Obig(\log(2+R))$ by~\autoref{prop:linear-depth}.

Two consecutive late reflected minima in this interval cannot occur at the same wall. Between the first exit and the next entrance the normal speed would have to decrease from positive to negative by at least an inverse power of $R$. On intervening direct passages the active height stays above its entrance value. Thus the total change there and in the Kasner epochs is exponentially small in a positive power of $R$ by~\autoref{lem:linearized-wall-remainder}. We apply~\autoref{prop:linear-rolling-reflections} with the ridge bound $h_R$ and sum over $R=e^\ell$.
\end{proof}

\subsection{The shear, torsion and frame across successive passages}
\label{subsec:linearized-integrated-STe}\label{subsec:linearized-symmetry-impulses}
\paragraph{Returning to the original variables.}
On each bounce $I=[l,u]$ we use the localized component $f^{\loc}$ of the shear, torsion or frame from~\autoref{sec:pointwise-estimates}. Elsewhere $f^{\loc}=f$. For fixed $K,\eta$ and a nonincreasing Gevrey radius we sum over the Kasner epochs and bounces on the common ball to obtain
\be
 \|f(t)-f(t_0)\|_{K,\eta}\leq\sum_{I=[l,u]}\Big(\int_l^u\|\del_v f^{\loc}(v)\|_{K,\eta}\,dv
 +\|(f-f^{\loc})(u)-(f-f^{\loc})(l)\|_{K,\eta;u}\Big).
\ee
The last norm uses the radius at $u$, also on an unfinished interval.

\Needspace{4\baselineskip}
\begin{proposition}[Time integrals controlling the first variations of shear, torsion and frame]\label{prop:linear-integrated-STe}
Under the hypotheses of~\autoref{lem:linearized-wall-remainder} and~\autoref{prop:basic-bounds-integrable}, along any normal line each component $f$ above satisfies
\be
 |f'(t)-f'(t_0)|\lesssim_{n,\Xi_{\ve}}\int_{t_0}^t \Phi_{2,0}(v)
 \big(e^{2\hstop(v)}\Ucal_{\dom}(v,x)+e^{-\hsub(v)/2}\big)\mathcal V_2(v)\,dv .
\ee
\end{proposition}
\begin{proof}
The discarded terms give the second weight by~\autoref{lem:linearized-wall-remainder}, since every wall height is nonnegative. For an active rate $2C_AW_A$, each spatial derivative or variation keeps the factor $W_A$. The equations for the active wall in~\autoref{sec:pointwise-estimates}, including the spatial derivative of the rate, therefore cost at most $C_{n,\Xi_{\ve}}\Phi_{2,0}\mathcal V_2 W_A$ by the order-two bounds~\eqref{equa-allbounds}. We use $W_A\leq e^{2\hstop}\Ucal_{\dom}$ from~\autoref{lem:squeezing-acceptable} and integrate.
\end{proof}

\paragraph{Time integral of the active symmetry-wall bracket.}
On a symmetry bounce against $m$ we put $Q(v)=\int_{t_i}^v J_m(s)\,ds$ with $J_m=2C_mW_m$. Write $C_*=C_m(t_i)$ and $\mathfrak r=w_m\cdot\del_t\vb-4C_m^2W_m$. At the exit of a complete reflected passage, integration gives
\be
 2 C_* Q(t_e)=-2w_m\cdot\vb(t_i)+\varepsilon_*,\qquad \varepsilon_*=w_m\cdot(\vb(t_e)+\vb(t_i))-\int_{t_i}^{t_e}\big(\mathfrak r+2(C_m-C_*)J_m\big)\,dv .
\ee
The normal error is estimated in~\autoref{prop:linear-normal-reflection}, and $C_m-C_*$ by~\autoref{prop:linear-symmetry-protected}. For $C_*\ne0$, the error in replacing $Q(t_e)$ by $-(w_m\cdot\vb(t_i))/C_*$ is $\varepsilon_*/(2C_*)$, bounded in the paired norm by $\tfrac12\|1/C_*\|_{K,\eta}\|\varepsilon_*\|_{K,\eta}$. By~\autoref{lem:local-wall-primitive}, $Q(v)=\widetilde\vb_m(v)-\widetilde\vb_m(t_i)-\int_{t_i}^v d_m(s)\,ds$ when $C_m$ stays nonzero. The leading variation at exit is $-(w_m\cdot\vb'(t_i))/C_*+(w_m\cdot\vb(t_i))C_*'/C_*^2$. All endpoints are fixed.

\paragraph{Transfer at the active wall.}
On the shear and frame components the operators
\be
 (\mathcal N_m S)_i{}^j=\delta_{im}S_{m-1}{}^j-\delta_{j(m-1)}S_i{}^m\quad(i<j),
 \qquad (\mathcal N_m e)_i=\delta_{im}e_{m-1}
\ee
satisfy $\mathcal N_m^2=0$. Integrating $\del_t F=J_m\mathcal N_m F+R_F$ gives
\be
 F(v)=F(t_i)+Q(v)\mathcal N_m F(t_i)
 +\int_{t_i}^v\big(\Id+(Q(v)-Q(s))\mathcal N_m\big)R_F(s)\,ds .
\ee
For $2C_1=\vT^1{}_{(n-1)n}$ a spatial derivative of $Q(v)$ occurs only when $m=2=n-1$.

\begin{proposition}[Change in the gravitational wall coefficient during a symmetry bounce]\label{prop:linear-curvature-coeff-transfer}
On a symmetry bounce against $m$ as in~\autoref{prop:linear-symmetry-protected}, put
\be
 D_m=\delta_{m,n-1}\vT^1{}_{(n-2)n}-\delta_{m,2}\vT^2{}_{(n-1)n},
 \qquad \chi=\delta_{n,3}\delta_{m,2}.
\ee
At any time $v$ of the passage and at a common Gevrey radius one has
\be
\aligned
 2 C_1(v)&=2C_1(t_i)+Q(v)D_m(t_i)
 -\chi\big(Q(v)^2\vT^2{}_{13}(t_i)+\ve_3(t_i)(Q(v))\big)+\mathcal R_m(v),\\
 \|\mathcal R_m(v)\|_{K,\eta}
 &\lesssim_{n,s}\sup_{t_i\leq s\leq v}
 \Big(1+\|Q(s)\|_{K,\eta}+\chi\big(\|Q(s)\|_{K,\eta}^2+\max_l\|\ehat_l Q(s)\|_{K,\eta}\big)\Big)\\
 &\qquad{}\cdot\int_{t_i}^v \Phi_{2|K}^{\mathrm{bou}}(s)(1+\eta V_K(s))\,ds .
\endaligned
\ee
For $n\geq4$ the leading change of $2C_1'$ is $Q(v)D_m'(t_i)+Q'(v)D_m(t_i)$. For $n=3$, $m=2$, one also varies the quadratic term and both factors in the spatial derivative.
\end{proposition}
\begin{proof}
\bse
With $k=1,i=n-1,j=n$ in the torsion equation of~\autoref{subsec:equations-dominant}, antisymmetry eliminates the term for $m=n$. Applying the same equation to $D_m$ gives
\be
 2\del_s C_1=J_m D_m-\chi\ve_3(J_m)+R_1,\qquad
 \del_s D_m=-2\chi J_m\vT^2{}_{13}+R_D .
\ee
Indeed, for $(n,m)=(3,2)$ the active terms in $\del_s\vT^1{}_{13}$ and $\del_s\vT^2{}_{23}$ are respectively $-J_2\vT^2{}_{13}$ and $J_2\vT^2{}_{13}$. In this case $\vT^2{}_{13}$ and $\ve_3$ vary only through the discarded terms by~\autoref{prop:linear-symmetry-protected}. With $q=Q(v)-Q(s)$ we thus obtain
\be
 \del_s\big(2C_1+qD_m-\chi(q^2\vT^2{}_{13}+\ve_3(q))\big)
 =R_1+qR_D-\chi\big(q^2\del_s\vT^2{}_{13}+(\del_s\ve_3)(q)\big).
\ee
We integrate from $t_i$ to $v$, expand $\del_s\ve_3$ in the fixed frame and apply the paired product estimate with~\autoref{lem:linearized-wall-remainder}.
\ese
\end{proof}

\section{Local existence, continuation and geometry of pointed rolling developments}

\label{sec:rolling-existence}

\subsection{Local construction and recovery of the Cauchy data}

\paragraph{Harmonic time and transported spatial coordinates.} We construct the development in the billiard gauge. Under the geometric hypotheses on the balls, \autoref{prop:two-restart} below propagates initial Gevrey regularity and rules out finite-time blow-up of the Sobolev norms while $g$, $g^{-1}$, $\ehat g$ and $\vK$ remain bounded. We use spatial flows preserving $d\vol_{\ehat}$ and hence the gauge. We then bound the frame and its inverse, control radial growth and the normal speed at entry, and give an integral criterion for continuation.
We use the local vacuum Cauchy theorem in wave coordinates and geometric uniqueness, as in~\cite{Choquet-book}. We first work with regular compatible data on a neighborhood of the initial ball. We solve $\Box_{g^{(n+1)}}t=0$ with constant initial value $t_0$ and future normal derivative $1/\hache(t_0)$. The gradient is timelike near the initial slice. We transport the initial spatial coordinates along the future normal with $t$ as parameter. In these coordinates the shift vanishes and the wave equation reads
\be
 0=-\frac1{\vL\sqrt{\det g}}\del_t\Big(\frac{\sqrt{\det g}}{\vL}\Big).
\ee
The initial ratio is the coordinate density of the volume form of $g_{\ehat}$, restricted to the initial ball. Hence on each $\Mcal_t\subset\Mcal$ the lapse is $\vL=\hache=d\vol_{g(t)}/d\vol_{\ehat}$. The triangular decomposition with positive diagonal recovers the frame and exponents uniquely in the prescribed ordering. The Einstein constraints hold by vacuum evolution. With strict initial inequalities, the initial Kasner condition~\eqref{eq:initial-kasner-cut} and a strict speed margin, we may restrict to a short pointed development. The relative velocity conditions for a specified future wall are hypotheses on the trajectory being followed.

\paragraph{Domain of dependence.}
For a causal curve $y$ arriving at $z$ at time $t$, we have $d_{\ehat}(y(u),z)\leq\int_u^t\ell(v)\,dv$. Thus a ball about $z$ of radius strictly larger than this integral at every earlier time excludes a first exit backwards. This determines where we need curvature estimates even for a nonnormal observer. For a moving center $\gamma$ and $u<t$, the two speed bounds give
\be
 d_{\ehat}(y(u),\gamma(u))
 \leq d_{\ehat}(y(t),\gamma(t))+2\int_u^t\ell(v)\,dv<r(u).
\ee
Applied up to the first possible exit, this includes the entire past in the pointed domain. Thus the solution is independent of auxiliary extensions outside the earlier ball. For a restart we apply the same argument from the new initial slice. Neither the algebraic lapse nor the differentiated equations require boundary values on the spacelike side.

\paragraph{Recovery of Sobolev regularity from the weighted energy.}
We describe a sufficient regularity criterion for restarting the geometric solution. We use regular reference balls of radii bounded above and away from zero, a uniform spacelike margin and a regular continuation of the observer and prescribed balls. We first recover the metric bounds from a finite number of orders in the energy.

\begin{lemma}[Uniform local existence time from a finite-order energy bound]\label{prop:restart-finite}
Consider a vacuum solution in the billiard-time gauge on $[\underline t,t_{\rm f})$, $t_{\rm f}<\infty$, with regular initial data on a neighborhood of the closed initial ball. Assume the preceding hypotheses on the nested balls, the observer and the spacelike lateral boundary. Suppose that for an integer $m>n/2+3$ and $R_2\geq R_*>0$ one has
\be
 \sup_{\underline t\leq t<t_{\rm f}}\mathcal E_{s,R_2(t)|m}(t;U)<\infty .
\ee
Then the exponents and frame are uniformly bounded in $H^{m+1}$ and the velocities, shear and torsion in $H^m$. The induced metric and second fundamental form are bounded in $H^{m+1}\times H^m$. The vacuum development can be restarted with a uniform positive geometric lifetime in the interior domain of dependence, in the billiard-time gauge.
\end{lemma}

\begin{proof}
\noindent{\bf 1.} \emph{Pointwise bounds for the inverse weights and the frame.}
The positive lower bound for $R_2$ controls the ordinary $H^m$ norm of each weighted component in~\eqref{eq:rolling-Gevrey-energy-correct}. Uniform Sobolev embedding first bounds $\vb$. Integrating $\del_t\va=\vb$ on each final ball bounds the exponents and hence all inverse weights. The second contribution now bounds the shear in $L^\infty$. For $P=(\ehat^{*i}(\ve_j))$ the equations $\del_t P=PA$ and $\del_t P^{-1}=-AP^{-1}$ have bounded coefficients, since $A_{ij}=e^{2\va^i-2\va^j}\vS_i{}^j$ for $i<j$ and vanishes otherwise. They bound the frame and its inverse from their initial values. We use the last two contributions to the energy and the inverse frame to recover $\ehat\va$ and $\ehat P$ in $L^\infty$.

\vskip.2cm
\noindent{\bf 2.} \emph{Recovery of the Cauchy norms.}
For each exponent or frame entry $F$ we express $\ehat_l F$ as a sum of the derivatives in the last two contributions to the energy multiplied by entries of the inverse frame and inverse exponential weights. These multipliers are smooth functions of the exponents and frame entries on a compact subset of their domain. The weighted gradients are bounded in $L^\infty$ by the hypotheses. For $1\leq j\leq m$ the finite Sobolev product and composition estimates therefore give
\be
 \|(\va,\ve)\|_{H^{j+1}}
 \leq C_m\big(1+\|(\va,\ve)\|_{H^j}+\mathcal E_{s,R_2|m}(t;U)^{1/2}\big).
\ee
Indeed, the term with $j$ derivatives on the multiplier uses the undifferentiated gradient in $L^\infty$, and the other extreme uses the multiplier in $L^\infty$. The intermediate terms follow by interpolation as in~\autoref{prop:HN-cham-conseq-1}, with constants uniform on this family of balls. Indeed, $m$ is fixed, $r$ has a positive lower bound on the finite interval and $F_{m,j}\leq(\widehat C_4 m)^j$ for $j\leq m$. The resulting constant is independent of the truncation of the Gevrey energy above $m$. Induction from $H^1$ proves the first bound. Multiplication by the inverse weights now gives the second, since $H^m$ is an algebra. Algebraic reconstruction gives the stated Cauchy norms.

\vskip.2cm
\noindent{\bf 3.} \emph{Uniform time of existence in wave coordinates.}
On each slice we choose wave coordinates with initial lapse $\hache$ and vanishing shift, imposing the wave coordinate relations on the remaining initial metric derivatives. These data have uniformly bounded $H^{m+1}\times H^m$ norms and the principal metric is uniformly hyperbolic. The local energy theorem for the reduced wave system gives a common positive lifetime. In a regular chart one may extend the wave data across the ball with bounded Sobolev norm, preserving strict hyperbolicity in a uniform collar by the uniform $C^1$ bounds. The constraints need hold only on the original ball, since the wave gauge constraints propagate there by domain of dependence. The first coordinate is the harmonic time constructed above. Uniform $C^2$ control gives a common interval on which it is temporal and the normal flow is a coordinate map. Uniqueness identifies the overlap. Taking the restart slice sufficiently close to $t_{\rm f}$ extends the geometric solution beyond $t_{\rm f}$ on the prescribed shrinking domain.
\end{proof}

\paragraph{Recovery of a positive Gevrey radius.}
A uniform energy bound at every order gives a common positive radius for the original variables. This radius may depend on the finite interval.

\begin{corollary}[Uniform Gevrey bounds before a finite endpoint]\label{cor:positive-restart-radius}
Under the hypotheses of~\autoref{prop:restart-finite}, suppose that the energy bound there holds uniformly in all finite orders. Then for some $R_{t_{\rm f}}>0$ the original variables and the inverse frame are bounded in $G^\infty_{s,R_{t_{\rm f}}}$ uniformly up to $t_{\rm f}$.
\end{corollary}

\begin{proof}
\noindent{\bf 1.} \emph{Pointwise bounds for the weighted terms.}
We denote by $g$ the collection of weighted entries in~\eqref{eq:rolling-Gevrey-energy-correct}. For each multi-index $I$ of length $j$ we apply the Sobolev embedding of~\autoref{lem:Sobolev-embedding} to $\ehat_I g$ with $k=0$. Since the spatial radii are bounded above and below, we sum the squares over $I$ and obtain the following bound with $m_{\rm Sob}=1+\lfloor n/2\rfloor$
\be
 \frac{(R_*/2)^j}{(j!)^s}
 \Big(\sum_{|I|=j}\|\ehat_I g\|_\infty^2\Big)^{1/2}
 \leq C\,2^{-j}(1+j)^{m_{\rm Sob}s}\mathcal E_{s,R_2|j+m_{\rm Sob}}(t;U)^{1/2}.
\ee
Indeed, for each $h\leq m_{\rm Sob}$ each multi-index of length $j+h$ occurs once, and $((j+h)!/j!)^s\leq C_{m_{\rm Sob}}(1+j)^{m_{\rm Sob}s}$ for fixed $s$. Summation in $j$ gives a uniform bound $M$ for $\|g\|_{G^\infty_{s,R_*/2}}$.

\vskip.2cm
\noindent{\bf 2.} \emph{Removal of the weights.}
Let $F$ consist of $\va$ and the frame matrix in the fixed frame. For each fixed index $l$ we have $\ehat_l F=B_l(F)g$, where the entries of $B_l$ are finite sums of products of inverse frame entries and inverse exponential weights. On the compact range of $F$, their derivatives of degree $k$ are bounded by $C L^k k!$ with common constants $C,L\geq1$. This follows by the geometric series for matrix inversion about each invertible matrix and the exponential series. By the ordered partition formula of~\autoref{subsec:Gevrey-calculus}, enlarging $L$ for the component count, we obtain
\be
 \|B_l(F)\|_{G^\infty_{s,R|j}}
 \leq C\sum_{k=0}^j\big(L\|F\|_{\dot{G}^\infty_{s,R|j}}\big)^k .
\ee
Indeed, the $k!$ is canceled by the ordering of the blocks and the remaining multinomial to the power $1-s$ is at most one. Whenever $L\|F\|_{\dot{G}^\infty_{s,R|j}}\leq1/2$ and $R\leq R_*/2$, we separate the last index of each nonempty multi-index to obtain
\be
 \|F\|_{\dot{G}^\infty_{s,R|j+1}}\leq R\sqrt n\max_l\|\ehat_l F\|_{G^\infty_{s,R|j}}
 \leq 2C_n C M R .
\ee
Choose $R_{t_{\rm f}}\leq R_*/2$ with $4LC_n C(1+M)R_{t_{\rm f}}\leq1$. The seminorm at order zero vanishes, so induction gives the estimate at every order. The same convergent series controls the inverse frame and the inverse weights, increasing $C,L$ at the outset to include these functions. Multiplying the remaining weighted entries by their inverse weights and passing to the limit proves the result.
\end{proof}

\subsection{A pointwise criterion for continuation at a finite time}

\label{subsec:two-restart}

\paragraph{The role of the linearized equations.}
We apply the symmetric system to spatial Lie derivatives. In this application each second derivative of the metric in a coefficient multiplies an undifferentiated metric variation. This allows us to close the estimate using only first derivatives in the supremum norm. Constants may depend on the finite interval and the reference geometry.

\begin{theorem}[Continuation in the billiard-time gauge]\label{prop:two-restart}
Let $n\geq3$ and let a vacuum development in the billiard-time gauge be given on $[t_0,t_{\rm f})$, $t_{\rm f}<\infty$, with regular balls of radii bounded away from zero, a uniform spacelike margin and a regular continuation of the observer and balls as in~\autoref{prop:restart-finite}. Suppose that $g,g^{-1},\ehat g$ and $\vK$ are uniformly bounded in $L^\infty$ in the fixed frame. If $m>n/2+3$ is an integer and the initial metric and second fundamental form belong to $H^{m+1}\times H^m$, one has
\bel{eq:finite-lie}
 \sup_{t_0\leq t<t_{\rm f}}\big(\|g(t)\|_{H^{m+1}(\Mcal_t)}
             +\|\vK(t)\|_{H^m(\Mcal_t)}\big)<\infty .
\ee
The geometric solution extends past $t_{\rm f}$ on the prescribed interior domain of dependence. For Gevrey data and reference geometry of order $s>1$, one also has a uniform positive Gevrey radius up to $t_{\rm f}$.
\end{theorem}

\paragraph{Verification from the rolling bounds at order two.}
To check~\eqref{eq:finite-geometric-test} from the rolling bounds~\eqref{equa-allbounds} through order two, suppose that $R^{-1},\Xi_{\va},\Xi_{\vS}$ and $\Xi_{\ve}$ are uniformly bounded on the finite interval. With $P=(\ehat^{*i}(\ve_j))$, the matrix of the metric in the fixed frame is
\be
 g=(P^{-1})^{\mathsf T}\operatorname{diag}(e^{-2\va^1},\ldots,e^{-2\va^n})P^{-1}.
\ee
Thus $g,g^{-1}$ and $\ehat g$ are bounded, and $e^{-\vatot}$ is bounded away from zero. By~\eqref{STab-expr}, $\vb$ and $\vS$ control the diagonal and upper triangular entries of the volume-rescaled Weingarten map in the moving frame. Lowering the upper index and using symmetry gives the remaining entries, and the change of frame is bounded. The hypotheses on the domains enter separately.

\paragraph{Proof of~\autoref{prop:two-restart}.}
We use the last two blocks of~\eqref{eq:energy-array} and keep the metric derivatives separately, so we never divide by $\vbtot$.

\noindent{\bf 1.} \emph{Volume-preserving spatial variations.}
Let $\omega=d\vol_{\ehat}$. We choose finitely many time-independent fields $V_\alpha$ preserving $\omega$ and spanning each tangent space, with uniformly bounded right inverse for the spanning matrix. In local coordinates with $\omega=w\,dx^1\cdots dx^n$, take two distinct indices $i,j$ and put
\be
 V=w^{-1}\big((\partial_j f)\partial_i-(\partial_i f)\partial_j\big),
 \qquad f=\chi x^j .
\ee
Here $\chi$ is supported in the chart and equals one on a smaller chart. Then $\operatorname{div}_{\omega}V=0$ and $V=w^{-1}\partial_i$ on the smaller chart. We use a finite cover of the initial closed ball in its reference neighborhood. In the Gevrey case use Gevrey cutoffs in the fixed atlas, as in~\autoref{lem-cutoff}. Equivalently a regular coordinate ball admits such a spanning family on a neighborhood without cutoffs. The right inverse can be chosen by the transpose and the inverse Gram matrix.

For each field we set $g'=\Lcal_{V_\alpha}g$ and $\vK'=\Lcal_{V_\alpha}\vK$. Its local flow $\psi_\lambda$ satisfies $\psi_\lambda^*\omega=\omega$. Consequently $d\vol_{\psi_\lambda^*g}/\omega=\psi_\lambda^*\hache$, and the shift remains zero since $\psi_\lambda$ is independent of time. Hence the variations satisfy both homogeneous linearized evolution equations and constraints. The argument is local at interior points and prescribes no boundary values for the variations.

\vskip.2cm
\noindent{\bf 2.} \emph{Recovery of the spatial derivatives.}
Write $D$ for fixed spatial differentiation. Set $U_0=(g,Dg,\vK)$ in fixed components and let $W$ collect the last two blocks $([\hache\vK'],[F])$ of~\eqref{eq:energy-array} for all the Lie derivatives in Step~1. We work with $V=(U_0,W)$. The block $U_0$ ranges in a compact set with positive definite metric. To recover $DU_0$ we use the contractions
\bse
\bel{eq:two-recovery}
 g^{ki}F_{kij}-g^{ik}F_{jik}=-\frac{n-2}{2}Z_j,\qquad
 \hache\nabla_k g'_{ij}=2F_{kij}+2g_{k(i}Z_{j)} .
\ee
Thus the correction $Z$ is determined by $F$. Expanding the Lie derivatives and using the right inverse from Step~1 gives
\be
 DU_0=A(x,g)W+f(x,U_0),\qquad W=\widetilde A(x,g)DU_0+\widetilde f(x,U_0).
\ee
Indeed $\vK'$ contains $V_\alpha^i\partial_i\vK$ and terms algebraic in $\vK$. In $\nabla g'$ the only second derivatives occur in $V_\alpha^i\partial_i Dg$, up to fixed changes of frame. Hence both leading matrices depend on $g$ and the fixed fields alone.

We use the linearized identities~\eqref{equa-dEABST} before estimating their coefficients. They hold on any vacuum background in this gauge. In the last two equations, the terms involving $D^2g$ or $D\vK$ in the remainders multiply $g'$, which is a function of $x,U_0$ here. The other coefficients depend only on $x,U_0$, as is seen directly from the connection and the first derivatives of the lapse. Keeping $[g']$ as a separate variable avoids the division by $\vbtot$ in~\autoref{lem:energy-coefficient-structure}. The equations for $U_0$ also involve $DU_0$ only linearly, by the ADM equations and the algebraic formula for the lapse. Substitution therefore gives
\bel{eq:finite-closed}
 \del_t V+\sum_i A^i X_i V=F_0(x,V),\qquad
 [\ehat_j,X_i]=\sum_l C_{ji}^l(x,V)\ehat_l .
\ee
\ese
The matrices act on each pair in $W$ as in~\eqref{eq:energy-array} and vanish on $U_0$. The source $F_0$ is affine in $W$ with coefficients depending on $x,U_0$. The fields $X_i$ depend on $x,g$, so $C$ depends only on $x,U_0$. All these functions are analytic in the unknowns, with spatial dependence through the fixed fields and finitely many of their derivatives.

\vskip.2cm
\noindent{\bf 3.} \emph{Finite orders.}
For $0\leq j\leq m-1$ we first show that
\bse
\be
 \|U_0\|_{H^{j+1}}\leq C_j(1+\|V\|_{H^j}).
\ee
In $D^j(AW)$ the term $AD^jW$ has the required bound. In every other term a derivative falls on $A(x,g)$ and $Dg$ is already in $U_0$. Replacing the remaining $W$ by its expression in Step~2 leaves products of derivatives of $U_0$ of total order at most $j$. For $j>0$ we use H\"older's inequality and the whole-ball interpolation estimate
\be
 \|D^l U_0\|_{L^{2j/l}}\leq C_j(1+\|U_0\|_{H^j})^{l/j},\qquad 1\leq l\leq j .
\ee
The term $D^j f$ obeys the same bound in $L^2$, and the case $j=0$ follows directly.

We now commute $j$ derivatives in~\eqref{eq:finite-closed}. Expanding $F_0$ with the second formula for $W$ leaves products of total order at most $j+1$ in $U_0$. A vector field commutator contains $q$ derivatives of $C$ and $j-q$ derivatives of $V$ for $0\leq q<j$. The same substitution again gives total order at most $j+1$. Interpolation at $j+1$ and the preceding estimate bound both contributions in $L^2$ by $C_j(1+\|V\|_{H^j})$. The divergence of each $X_i$ is bounded and the lateral flux has favorable sign. Summing the symmetric estimates through $j$ yields
\be
 \del_t\|V\|_{H^j}\leq C_j(1+\|V\|_{H^j})
\ee
\ese
with the upper derivative understood by regularization. The initial norm through $m-1$ is finite. Integrating and using the first estimate in this step gives~\eqref{eq:finite-lie}. For finite regularity we first regularize in the interior, apply the estimates on slightly smaller spacelike domains and exhaust the given balls. The constants stay uniform since their radii stay bounded away from zero. The geometric restart of~\autoref{prop:restart-finite} applies. To keep the same orders after passing from wave coordinates to transported spatial coordinates, we also solve~\eqref{eq:finite-closed} locally with the induced $H^{m-1}$ data for $V$. This symmetric system has a uniform lifetime since $m-1>n/2+1$. The geometric solution in transported coordinates has at least $H^{m-2}$ regularity for $V$. Indeed the shift in wave coordinates is in $H^{m+1}$, so its flow is locally in $H^{m+1}$ and the pullback of the metric is in $H^m$. Both solutions agree by the $L^2$ difference estimate on the common domain of dependence, since $m-2>n/2+1$ and the lateral boundary remains spacelike on a uniform short interval. Step~2 then restores the full orders for the metric and second fundamental form.

\vskip.2cm
\noindent{\bf 4.} \emph{A positive radius at the endpoint.}
We take $m_{\rm Sob}=1+\lfloor n/2\rfloor\leq m-1$ and set $V_j=(\sum_{|I|=j}\|\ehat_I V\|_{H^{m_{\rm Sob}}}^2)^{1/2}$. At fixed $m_{\rm Sob}$ we take the sum of squares of all ordered derivatives through $m_{\rm Sob}$ in defining the squared norm. For finite $N$ put
\bse
\be
 P_N=\sum_{j=1}^N \frac{R^jV_j}{(j!)^s},\qquad
 J_N=\sum_{j=1}^N j\,\frac{R^jV_j}{(j!)^s}.
\ee
Here $V_0$ is bounded by Step~3. The algebra constant of $H^{m_{\rm Sob}}$ is uniform. As long as $P_N\leq\varepsilon$ for a sufficiently small fixed $\varepsilon$ and $R$ is small enough, the summed positive blocks of $C,F_0$ are bounded by $C_{t_{\rm f}}(P_N+R)$. To see this, include the fixed fields, whose positive sums are $\Obig(R)$, and use the ordered partition formula of~\autoref{subsec:Gevrey-calculus}. The $l$th derivative of the analytic function evaluated at $V$ has $H^{m_{\rm Sob}}$ norm at most $A_{t_{\rm f}} L_{t_{\rm f}}^l l!$ by the fixed-order chain rule and the bounded $H^{m_{\rm Sob}}$ norm. In the ordered expansion the factorial weights leave at most $1/l!$ for the sum over ordered positive blocks. The resulting geometric series converges for small $\varepsilon,R$, uniformly in $N$.

For the commutator with $q$ preceding derivatives on $C$ the normalized coefficient is $\binom jq^{1-s}(j-q)/(q+1)\leq j-q$. After summing, these terms cost $C_{t_{\rm f}} J_N$. The additional commutators from the $m_{\rm Sob}$ outer derivatives have at most $m_{\rm Sob}-1$ derivatives on $C$ and cost at most $C_{t_{\rm f}} V_j$ by the fixed-order product bound in $H^{m_{\rm Sob}}$. Thus
\bel{eq:finite-radius}
 \del_t P_N\leq C_{t_{\rm f}}(P_N+R)+(C_{t_{\rm f}}+\dot R/R)J_N .
\ee
\ese
Choose $R(t)=R_*\exp(-L(t-t_0))$ with $L>2C_{t_{\rm f}}+1$, and take $R_*$ small enough that the initial positive sum is at most $\varepsilon/4$ and $C_{t_{\rm f}} R_*\leq\varepsilon/4$. Such an initial choice is possible since the reconstruction of $V$ uses only two additional derivatives of the Gevrey data. As $J_N\geq P_N$, the inequality improves $P_N\leq\varepsilon$ uniformly in $N$. Monotone convergence and Sobolev embedding give a positive radius independent of time up to $t_{\rm f}$. The same product and composition estimates in Step~2 recover the original variables. This argument can also be applied on a short uniform geometric extension, using the bounded lower norms there and the same smaller initial radius.\hfill$\square$

\subsection{Uniform bounds for the frame and its inverse}

\paragraph{Integrated bound for the evolution of the frame.}
We now bound the frame without requiring a small total displacement. We work on the ball at the observation time and keep each spatial point fixed throughout its past. We take all initial bounds on a prescribed neighborhood of the initial center.

\begin{proposition}[Uniform bound on the Iwasawa frame over successive passages]\label{prop:frame-data}
Assume the hypotheses of~\autoref{prop:basic-bounds-integrable}, nonnegative wall heights, $\hcomp(t)\geq c(2+t)^\eta$ and $e^{\hstop(t)}\leq C_0\log t$. Suppose $(1+|\va|)\Phi_{2,\mathrm{rel}}\leq1$ and the initial positions range in a compact subset of the future timelike cone. Then the entries of the frame matrix and its inverse are bounded by a constant depending only on the initial bounds, the dimension and the prescribed rates. This constant is independent of the bootstrap frame bound, the final time and the truncation order.
\end{proposition}
\phantomsection\label{rates:use:12683}
\begin{proof}
\noindent{\bf 1.} \emph{Integrability of the weighted potential.}
We put $Y=-G(\va,\vb)=\rho\dot\rho$. We use the differential calculation in~\autoref{prop:rolling-rho-decay}, valid up to the observation time. Positivity of $Y$, the error hypothesis and the integral bound~\eqref{intUdomplus} give
\bse
\be
 Y(t)+2\int_{t_0}^t\sum_A (w_A\cdot\va) C_A^2 W_A\,du
 \leq Y(t_0)+C_n\int_{t_0}^t\Ucal_{\dom}\,du
 \leq Y(t_0)+C_n'\vbtot(t_0).
\ee
The initial timelike margin gives $\rho^2\geq-G(\va(t_0),\va(t))\geq c_0\vatot(t)$ with $c_0>0$ uniform on the initial neighborhood. Thus $\Ucal_{\dom}\leq Y^2/\rho^2\leq C(2+t)^{-\eta}$. For a wall with $|C_A|\geq e^{-\hstop}$ this implies $w_A\cdot\va\geq(\eta/2)\log t-\hstop-C$. Every other wall has $w_A\cdot\va\geq\hsub$ by ridge separation and the first wall alternative. Consequently $\log t\leq C(1+w_A\cdot\va)$ for every wall, and
\be
 \int_{t_0}^t e^{\hstop}\Ucal_{\dom}\,du\leq C.
\ee
\ese
Indeed, $e^{\hstop}\leq C(1+w_A\cdot\va)$ for each $A$, so the two preceding integral bounds apply after summation over the walls. The comparison with the fixed frame enters the smallness hypothesis through~\eqref{eq:relative-wall-factor}. Once this hypothesis holds, the integral bound is independent of the bootstrap frame constant.

\vskip.2cm
\noindent{\bf 2.} \emph{Triangular evolution of the frame and its inverse.}
We write $P=(\ehat^{*i}(\ve_j))$ and $A_{ij}=e^{2\va^i-2\va^j}\vS_i{}^j$ for $i<j$, with zero entries elsewhere. Before multiplying by $P$, the estimates in the proof of~\autoref{prop:basic-bounds-frame} give
\be
 \|A\|\leq C_n(e^{\hstop}\Ucal_{\dom}+\Xi_{\vS}e^{-2\hsub}).
\ee
Since $\Phi_{2,0}\geq\Xi_{\vS}^2$ and $\Phi_{2,\mathrm{rel}}\leq1$ in~\eqref{eq:relative-wall-factor}, the second term is bounded by $C_n e^{-\hsub}$. This function is integrable by the growth condition in~\autoref{def:rolling-triple}. Hence $\int_{t_0}^t\|A\|\,du\leq L$ uniformly, with $L$ determined by the preceding data and rates. In the equations $\del_tP=PA$ and $\del_t P^{-1}=-AP^{-1}$ every product of $n$ strictly upper triangular matrices vanishes. Iterating the integral equations in the Euclidean operator norm therefore gives
\be
 \max(\|P(t)\|,\|P(t)^{-1}\|)
 \leq \max(\|P(t_0)\|,\|P(t_0)^{-1}\|)
       \sum_{j=0}^{n-1}\frac{L^j}{j!}.\qedhere
\ee
\end{proof}

\paragraph{First derivatives of the exponents and the frame at a finite endpoint.}
On $[\underline t,t_{\rm f})$ with $t_{\rm f}<\infty$ and regular data at $\underline t$, we can also test~\eqref{eq:finite-geometric-test} directly in the evolution equations. With $P,A$ as in the proof of~\autoref{prop:frame-data}, this condition is equivalent to
\bel{eq:finite-primitives}
 \sup_{\underline t\leq v<t_{\rm f}}\Bigl(
 \|(\vb,\vS)(v)\|_\infty+
 \Bigl\|\int_{\underline t}^v\ehat\vb\,du\Bigr\|_\infty+
 \Bigl\|\int_{\underline t}^v P(\ehat A)P^{-1}\,du\Bigr\|_\infty
 \Bigr)<\infty .
\ee
We take the norms on $\Mcal_v$ after integration at fixed spatial points. Indeed, bounded $\vb,\vS$ first give bounded $\va,A$ and hence bounded $P,P^{-1}$ on this finite interval. The fixed frame commutes with $\del_t$, so we have
\be
 \del_t(\ehat\va)=\ehat\vb,\qquad
 \del_t\big((\ehat P)P^{-1}\big)=P(\ehat A)P^{-1}.
\ee
In the second identity the two terms containing $(\ehat P)A$ cancel. In particular we need only bound the time integrals themselves. Thus~\eqref{eq:finite-primitives} controls $\ehat\va,\ehat P$, and the reconstruction in~\autoref{subsec:two-restart} gives~\eqref{eq:finite-geometric-test}. Conversely, under~\eqref{eq:finite-geometric-test} the metric matrices range in a compact subset of the positive definite matrices. The triangular decomposition of~\autoref{def:Iwasawa} is smooth there. This bounds $\va,P,P^{-1}$ and their first derivatives, while~\eqref{STab-expr} bounds $\vb,\vS$. Integrating the two identities gives~\eqref{eq:finite-primitives}.

\paragraph{Choice of the initial ball.}
We choose $\Xi_{\ve}$ on the initial neighborhood as the larger of two and twice the supremum of the preceding majorant. We check the smallness of~\eqref{eq:relative-wall-factor} with this choice of $\Xi_{\ve}$. In~\eqref{mathringR-3-value} we then take $\ell=n(1+\Xi_{\ve})e^{-(n-1)\hsub}$. The resulting initial ball must lie in this neighborhood and within the regularity radius. The speed estimate uses $\|P\|$ and the gradient comparison uses $\|P^{-1}\|$. The constant factor in the radius leaves its logarithmic derivative unchanged, also on a partial bounce.

\paragraph{Spacelike margin at the endpoint.}
To check the spatial margin when the prescribed speed bound holds, fix a time $u<t_{\rm f}$. The ball obtained by enlarging $\Mcal_t$ at its center by $\int_u^t\ell$ and allowing for the motion of the center leaves a radial gap at least
\be
 r(u)-r(t)-2\int_u^t\ell(v)\,dv=\int_u^t\ell(v)\,dv .
\ee
For $t$ close to $t_{\rm f}$ this has a strictly positive lower bound with $u$ fixed. On the limiting lateral sphere the inward speed relative to a causal curve has a margin at least $\ell(t_{\rm f})>0$. With the regular extension of the balls and observer stipulated in~\autoref{subsec:existence-statement}, this strict inequality persists for a short time on the geometric extension. This proves the geometric extension on the prescribed balls. To continue the same observer as a timelike curve one also requires its extended tangent to be timelike at $t_{\rm f}$.

\subsection{Radial growth and persistence of compression}
\label{subsec:reference-radius}

\paragraph{Growth along a normal line.}
We now estimate the growth of the hyperboloidal time $\rho$ along each normal line. We show that compression persists up to the first possible failure of the other rolling conditions. The radial estimates also enter the count of wall passages and the bounds on the weighted energies.

\paragraph{The angular margin.}
We work on any normal line in a pointed rolling development. We use $Y=-G(\va,\vb)=\rho\del_t\rho$ and $\rho^2=-G(\va,\va)$. Constants in the estimates below are uniform for compact sets of initial positions in the future timelike cone, with the initial total speed bounded above and bounded away from zero.

\Needspace{6\baselineskip}
\begin{lemma}[Ridge separation and lower bounds on radial velocity]\label{lem:ann-margin}
In dimensions $3\leq n\leq9$, under the fundamental rolling conditions~\eqref{std-rolling-fun}, for a future causal velocity one has
\bel{eq:ann-margin}
 \rho^2\gtrsim_n \vatot\fsub(\vatot),\qquad
 Y\gtrsim_n \vbtot\fsub(\vatot)\geq \vbtot\hsub(t).
\ee
\end{lemma}
\phantomsection\label{rates:use:12761}
\begin{proof}
We apply the geometric bounds under ridge separation~\eqref{eq:geometric-ridge-bounds} of~\autoref{lem:global-ridge-squeezing} and use $\fsub(\vatot)\geq\fsub(\hcomp(t))=\hsub(t)$. This part of the argument uses only the geometry of the chamber and future causality.
\end{proof}

\paragraph{A summable estimate for the logarithmic derivative.}
Integrating the potential bounds $Y$ from above. For the lower bound we compare logarithmic derivatives of $Y$ and the decreasing velocity component in the squeezing estimate.

\begin{proposition}[Uniform growth of the hyperboloidal time]\label{prop:ann-radial}
Let $3\leq n\leq9$. Consider a rolling development defined on a finite time interval and satisfying the hypotheses of~\autoref{prop:frame-data} and the fundamental rolling conditions~\eqref{std-rolling-fun}. Suppose $\hsub(t)\gtrsim t^\eta$ for some $0<\eta<1/2$ and $\max_A|C_A|\lesssim(2+t)^q$ for some fixed $q\geq0$. Then for $t_0\leq \underline t\leq t$ on each normal line one has the \niceword{radial estimates}
\bel{eq:ann-radial}
 \Bigl|\log\frac{Y(t)}{Y(\underline t)}\Bigr|
 \leq C(2+\underline t)^{-\eta}\log^2(2+\underline t),\qquad Y(t)\asymp1,\qquad \rho(t)\asymp\sqrt{2+t}.
\ee
On an infinite line there exists $Y_\infty>0$ such that $\rho^2(t)=2Y_\infty t+\Obig((2+t)^{1-\eta}\log^2(2+t))$.
\end{proposition}
\begin{proof}
We fix $V\in\Chamberred(w)$ with $V_{\mathrm{tot}}=1$ and put $W=G(-V,\vb)\asymp\vbtot$. By the differential squeezing estimate~\eqref{bound-NGVb-corr} and compression we have $c/(2+t)\leq W\leq C$ and $-\del_tW\asymp\Ucal_{\dom}$. The Hamiltonian and velocity errors in~\autoref{lem:squeezing-acceptable} give
\be
 \del_tY=2\sum_A(1-w_A\cdot\va)C_A^2W_A
 +\Obig\big((1+|\va|)\Phi_{2,\mathrm{rel}}\Ucal_{\dom}\big).
\ee
For $w_A\cdot\va\leq(2q+6)\log t$ we keep the potential. For larger heights we use $(1+w_A\cdot\va)W_A\lesssim e^{-w_A\cdot\va}$. The bound on $(1+|\va|)\Phi_{2,\mathrm{rel}}$ and~\autoref{lem:ann-margin} yield
\bel{eq:ann-logY}
 |\del_t\log Y|\lesssim(2+t)^{-\eta}\log t\,(-\del_t\log W)+(2+t)^{-3}.
\ee
On any portion of $D\leq2+t\leq2D$ the integral of $-\del_t\log W$ is at most $\log(CD)$. We sum~\eqref{eq:ann-logY} on successive dyadic intervals starting at $2+\underline t$, including the last partial interval. This proves the first bound. Taking $\underline t=t_0$ and integrating $\del_t(\rho^2)=2Y$ proves the two comparisons. On an infinite line the same estimate gives the Cauchy criterion for $\log Y$ and the stated remainder after integration.
\end{proof}

\paragraph{Uniformity over the initial region.}
We first control $Y$ uniformly in the initial scale $L$. Let $M$ be the product of the constant in $\vatot\fsub(\vatot)\leq C_n\rho^2$ from~\eqref{eq:ann-margin} and the upper bound for $\rho^2/(2+t)$ obtained from~\eqref{eq:balanced-scales} while $Y\leq2$. For the compression estimate we use $\fsub(y)\gtrsim\sqrt y$ for large $y$, $\hcomp(t)=o(\sqrt t)$ and the following inequality for all large $t$
\bel{eq:strict-compression-input}
 16y\max\bigl(\del_t\hcomp(t),\hcomp(t)/t\bigr)<1
 \qquad\text{whenever}\quad y\fsub(y)\leq M(2+t).
\ee

\begin{proposition}[Strict compression up to the first stopping time]\label{prop:strict-compression}
Let $3\leq n\leq9$. Assume the preceding rate bounds and the initial comparisons~\eqref{eq:balanced-scales}. Up to a possible first loss of compression assume the hypotheses of~\autoref{prop:ann-radial} on the development satisfying the bootstrap hypotheses, with initial compactness for $\va(t_0)/L$ in place of compactness for $\va(t_0)$, with $\max_A|C_A|\leq C(2+t)^q$ uniformly in $L$, time and the normal line. Then, for all sufficiently large $L$, one has the following bounds on every such line up to and including any endpoint reached
\bel{eq:strict-compression}
\vatot\geq c_1\sqrt{2+t}>\hcomp(t),\qquad
 t\,\vbtot\geq c_2(2+t)^{1/3},\qquad
 t\,\vbtot>\max\bigl(\hcomp(t),t\del_t\hcomp(t)\bigr).
\ee
Throughout the interval one also has $1/8<Y<2$ and $\rho^2\asymp 2+t$. The lower bound constants depend only on the dimension, the initial comparisons and the lower comparison constant for $\fsub(y)/\sqrt y$.
In particular, for $t\geq2t_0$ the condition $\rho^2(t)\leq\epsilon t$ would give an average of $Y$ on $[t_0,t]$ at most $\epsilon$, since $\del_t(\rho^2)=2Y$. The lower bound excludes this event for $\epsilon\leq1/8$.
\end{proposition}
\phantomsection\label{rates:use:12807}

\begin{proof}
\noindent{\bf 1.} \emph{The radial estimate on a finite interval.}
We give the uniformity argument directly, since the unscaled initial positions grow with $L$. Fix $V$ as in the proof of~\autoref{prop:ann-radial}. Then $W=G(-V,\vb)\asymp_n\vbtot$ and $-\del_t W\asymp_n\Ucal_{\dom}$ by~\eqref{bound-NGVb-corr}. On any initial interval where $1/8\leq Y\leq2$, integration of $\del_t(\rho^2)=2Y$ gives $\rho^2\asymp2+t$ with constants independent of $L$ and the compression rate. The ridge inequality~\eqref{eq:ann-margin} and $\fsub(y)\gtrsim\sqrt y$ give
\bse
\be
 \sqrt{2+t}\lesssim\rho\leq\vatot\lesssim(2+t)^{2/3},\qquad
 Y\gtrsim \vbtot\sqrt{\vatot}\gtrsim W(2+t)^{1/4}.
\ee
Future causality gives $Y\leq2\vatot\vbtot$, so $W\gtrsim(2+t)^{-2/3}$. Its upper bound follows from monotonicity. In~\eqref{eq:hyperboloidal-time-identity} the relative error is $\Obig(\Ucal_{\dom})$ by the hypotheses of~\autoref{prop:frame-data}. For $w_A\cdot\va>(2q+6)\log t$ the corresponding summand is $\Obig(C^2(2+t)^{-6})$. The other summands are bounded in sum by $C_q\log t\,\Ucal_{\dom}$. Thus the refinement of~\eqref{eq:ann-logY} on this interval reads
\be
 |\del_t\log Y|\lesssim_q (2+t)^{-1/4}\log t\,(-\del_t\log W)+C^2(2+t)^{-6}.
\ee
\ese
On any portion of $D\leq2+t\leq2D$ the integral of $-\del_t\log W$ is $\Obig(\log D)$. Summing from $2+t_0$, including the last partial interval, bounds $|\log(Y/Y(t_0))|$ by $C'(2+t_0)^{-1/4}\log^2(2+t_0)+C'C^2(2+t_0)^{-5}$. For fixed rates this is less than $\log 2$ for large $L$, uniformly in the endpoint and the line. Continuity therefore keeps $Y$ strictly between $1/8$ and $2$.

\vskip.2cm
\noindent{\bf 2.} \emph{Choice of the compression rate.}
Since $Y\leq2\vatot\vbtot$, Step~{\bf 1} gives $16\vatot\vbtot>1$ and hence $t\,\vbtot\gtrsim(2+t)^{1/3}$. Now $\vatot\fsub(\vatot)\leq M(2+t)$, so the rate bounds apply with $y=\vatot$. The lower bound on $\rho$ gives the strict position estimate. These estimates hold up to the endpoint on every normal line in the current ball.

For~\eqref{eq:rates-ridge}, $y\fsub(y)\leq M(2+t)$ gives $y\lesssim_M(2+t)^{2/3}$, so a sufficiently small fixed $c_{\rm comp}$ suffices. For~\eqref{eq:rates-logarithmic} it gives $y\lesssim_M\sqrt{2+t}\,\Lambda(t)^{\beta/2}$, since $\fsub\geq1$ implies $\Lambda(y)\lesssim_M\Lambda(t)$. The left-hand side of the rate test is then $O_M(c_{\rm comp}\Lambda(t)^{\beta/2-\alpha})$. This suffices if $2\alpha>\beta$, or if $2\alpha=\beta$ and $c_{\rm comp}$ is small. We fix the rates before increasing $L$.\qedhere
\end{proof}

\paragraph{The incoming sign before any decrease in height.}
By the time the solution reaches an entrance, the switching level may have increased during the preceding Kasner epoch. We show that, for the prescribed rates and initial scales of~\autoref{subsec:rolling-rates}, it cannot catch a trajectory moving away from the wall. The uniform bounds in~\autoref{prop:strict-compression} suffice to choose the rate once for the whole family. The argument uses only the evolution up to the entrance and applies before any subsequent turn or exit. This is an estimate on the reference line. We pass to the whole ball in~\autoref{subsec:observed-impulses}.

\begin{corollary}[Incoming normal speed in terms of the separation from ridges]\label{cor:uniform-entry}
Let $3\leq n\leq9$. Assume the initial comparisons~\eqref{eq:balanced-scales} and the bootstrap bounds of~\autoref{prop:strict-compression} and~\autoref{prop:finite-passage}, with uniform polynomial bounds. Take~\eqref{eq:single-ridge-law}--\eqref{eq:common-switching} with $c_{\rm comp}$ small, or~\eqref{eq:rates-logarithmic} with $2\alpha>\beta$, allowing $2\alpha=\beta$ for $c_{\rm comp}$ small. For all sufficiently large $L$, at every entrance $l_i$ following a Kasner epoch starting at $s_i$, even if the observation ends at $l_i$, one has
\bel{eq:uniform-entry}
 \inf_{s_i\leq v\leq l_i}\big(-w_{A_i}\cdot\vb(v,x_*)\big)
 \gtrsim\frac{\fsub(\vatot(s_i,x_*))}{l_i-s_i}
 {\gtrsim
 \begin{cases}
 (2+l_i)^{-1+\gamma^2/(1+\gamma)},&\text{power law},\\
 (2+l_i)^{-1/2}\Lambda(l_i)^{-3\beta/2},&\text{logarithmic law}.
 \end{cases}}
\ee
The comparison is uniform in the entrance and the endpoint. {In particular the power $-5/6$ corresponds to $\gamma=1/2$. For the logarithmic law the loss relative to $(2+l_i)^{-1/2}$ is only logarithmic.}
\end{corollary}
\phantomsection\label{rates:use:12847}

\begin{proof}
\noindent{\bf 1.} \emph{The time available for the threshold to increase.}
Work on the reference line and put $A_*=\vatot(s_i,x_*)$, $v_*=\vbtot(s_i,x_*)$ and $z=w_{A_i}\cdot\va$. The estimates of~\autoref{prop:strict-compression} give $1/8<Y<2$ and $\rho^2\asymp 2+t$, uniformly in the initial scale. Since $\rho\leq\vatot$, $Y\leq2\vatot\vbtot$ and~\eqref{eq:geometric-ridge-bounds} holds, we obtain
\bse
\be
 (2+s_i)^{1/2}\lesssim A_*\lesssim(2+s_i)^{2/3},\qquad v_*\geq\frac{1}{16A_*}.
\ee
Throughout the preceding Kasner epoch all wall heights on the reference line labelled $x_*$ are at least $\hsub/3$. Thus~\eqref{eq:relative-wall-remainders} and the uniform polynomial coefficient bounds, with $\hsub(t)\gtrsim t^\eta$ from~\autoref{prop:finite-passage}, yield for every fixed $m>0$
\be
 \int_{s_i}^{l_i}|\del_t\vb(u,x_*)|\,du
 \lesssim_m (2+s_i)^{-m}.
\ee
Indeed, we integrate a polynomial times $e^{-2\hsub(u)/3}$ up to infinity. For fixed rates and large $L$, it follows that $v_*/2\leq\vbtot(u,x_*)\leq2v_*$ throughout the epoch.
At the entrance, $Y(l_i)\leq2$ and~\eqref{eq:geometric-ridge-bounds} give $v_*\fsub(\vatot(l_i,x_*))\lesssim 1$. Integrating $\del_t\vatot=\vbtot$, we conclude that
\be
 \fsub(\vatot(l_i,x_*))\lesssim A_*,\qquad
 2+l_i\lesssim A_*\vatot(l_i,x_*)\lesssim A_*^3.
\ee
\ese
Here we used $2+s_i\lesssim A_*^2$, $v_*^{-1}\lesssim A_*$ and $\fsub(y)\gtrsim\sqrt y$. For each of these choices the constants in these comparisons are independent of $c_{\rm comp}$ and $L$ once $L$ is large for the chosen rates.

\vskip.2cm
\noindent{\bf 2.} \emph{The height at the two endpoints.}
At $s_i=t_0$, the initial Kasner condition~\eqref{eq:initial-kasner-cut} gives $z(s_i)\geq\fsub(A_*)$. Otherwise the previous wall has height at least $2\hsub(u)/3-o(1)$ throughout the epoch, by concavity and Step~{\bf 1}, as in~\autoref{prop:moving-entrance}. The error is uniform since the duration is polynomial in $2+s_i$. Thus the two walls differ, and ridge separation again gives $z(s_i)\geq\fsub(A_*)$.

For~\eqref{eq:common-switching} we use $2+l_i\lesssim A_*^3$ and $\fsub(A_*)\gtrsim\sqrt{A_*}$. For~\eqref{eq:rates-logarithmic}, Step~{\bf 1} gives $\vatot(l_i,x_*)\lesssim A_*\Lambda(A_*)^\beta$, hence $2+l_i\lesssim A_*^2\Lambda(A_*)^\beta$. We evaluate the increasing threshold at these upper bounds. For fixed $c_{\rm comp}$, as $L\to\infty$ we obtain
\be
 \frac{\hsub(l_i)}{\fsub(A_*)}\leq o(1)+C
 \begin{cases}
  \sqrt{c_{\rm comp}} & \text{in~\eqref{eq:common-switching}},\\
  c_{\rm comp}\Lambda(A_*)^{\beta/2-\alpha}&\text{in~\eqref{eq:rates-logarithmic}},
 \end{cases}
\ee
with $C$ independent of $c_{\rm comp}$. Thus $z(l_i)=\hsub(l_i)/3\leq\fsub(A_*)/2$ in both cases.
The mean of $-\del_t z$ on the preceding Kasner epoch is at least $\fsub(A_*)/(2(l_i-s_i))$. By Step~{\bf 1}, $\fsub(A_*)/(l_i-s_i)\gtrsim A_*^{-5/2}\gtrsim(2+s_i)^{-5/3}$. The oscillation of $\del_t z$ is smaller than half this lower bound by Step~{\bf 1}, uniformly after increasing $L$ once more. We obtain
\be
 \inf_{s_i\leq u\leq l_i}(-\del_t z(u))\geq\frac{\fsub(A_*)}{4(l_i-s_i)}.
\ee
{To express this estimate in terms of the entrance time, put $y=\vatot(l_i,x_*)$. Step~{\bf 1} gives $2+l_i\lesssim A_*y$ and $\fsub(y)\lesssim A_*$. For the power law, $y\lesssim A_*^{1/\gamma}$, hence $A_*\gtrsim(2+l_i)^{\gamma/(1+\gamma)}$. For the logarithmic law, $y\lesssim A_*\Lambda(l_i)^\beta$ since $y\lesssim (2+l_i)^{2/3}$. Thus $A_*\gtrsim\sqrt{2+l_i}\,\Lambda(l_i)^{-\beta/2}$. Inserting these bounds into $\fsub(A_*)/(2+l_i)$ proves~\eqref{eq:uniform-entry} without using any later time.\par}
\end{proof}

\subsection{A criterion for continuation with integrable coefficients}
\label{subsec:integrable-continuation}

We give a criterion that applies, in particular, on a final Kasner epoch starting at $t_K$. For both primitives in~\eqref{eq:finite-primitives}, the lapse gives a cancellation in the evolution of the volume-rescaled Weingarten map, avoiding separate spatial derivatives of $\vb$ and $\vS$.

\begin{proposition}[An integral criterion for Sobolev continuation at a finite time]\label{prop:kasner-integral}
Under the rolling margins~\eqref{eq:rolling-strengthened} and the assumptions on the observer and the shrinking balls in~\autoref{subsec:existence-statement}, with initial metric and second fundamental form in $H^{N+1}\times H^N$ at $t_K$, $N>n/2+3$, consider a vacuum development in the billiard-time gauge on $[t_K,t_{\rm f})$, $t_{\rm f}<\infty$, and set $P=(\ehat^{*i}(\ve_j))$. For the geometric bound~\eqref{eq:finite-geometric-test} from $t_K$ it suffices that
\bel{eq:kasner-integral}
 \int_{t_K}^{t_{\rm f}}\|(\vb,\vS,\ehat\va,\ehat P)(u)\|_{L^\infty(\Mcal_u)}\,du<\infty .
\ee
In fact, one has~\eqref{eq:finite-lie} with $m=N$ and for $t_K\leq v<t_{\rm f}$ one also has
\bse
\bel{eq:kasner-first-test}
 \Bigl\|\int_{t_K}^v\ehat\vb\,du\Bigr\|_{L^\infty(\Mcal_v)}
 \leq C_{N,t_{\rm f}}(v-t_K),
\ee
\be
 \Bigl\|\int_{t_K}^v P(\ehat A)P^{-1}\,du\Bigr\|_{L^\infty(\Mcal_v)}
 \leq C_{N,t_{\rm f}}\int_{t_K}^v \max_{i<j}\|e^{2\va^i-2\va^j}(u)\|_{L^\infty(\Mcal_u)}\,du ,
\ee
\ese
where $A_{ij}=e^{2\va^i-2\va^j}\vS_i{}^j$ for $i<j$ and $A_{ij}=0$ otherwise. The constants depend only on $n,N,t_{\rm f}$, the reference geometry and domain bounds, the initial Sobolev norms and lower bound for the metric, and the integral in~\eqref{eq:kasner-integral}.
\end{proposition}

The geometric bound~\eqref{eq:finite-geometric-test} implies~\eqref{eq:kasner-integral} by the triangular decomposition. Alternatively, under the first-order bounds~\eqref{equa-allbounds}, the integrand is at most $C_n(\deltab+\Phi_{1,0}+\Xi_{\ve}/R_\infty)$. Since $\Xi_{\va}\geq1$, a fixed frame bound and integrability of $\Phi_{1,0}$ in~\eqref{equa-Phione} suffice.

A useful sufficient condition involves only the velocity and the shear. Each of their spatial derivatives can be integrated with a factor equal to the time remaining up to $t_{\rm f}$. More precisely, it suffices that
\bse
\be
 \int_{t_K}^{t_{\rm f}}\!\Bigl(\|(\vb,\vS)(u)\|_\infty
 +(t_{\rm f}-u)\|(\ehat\vb,\ehat\vS)(u)\|_\infty\Bigr)du<\infty .
\ee
Indeed $\del_t\va=\vb$ and $\del_t P=PA$ first bound $\va,P,P^{-1}$ by integration and Gronwall's inequality. Since the balls are nested, integrating $\del_t\ehat\va=\ehat\vb$ gives
\be
 \int_{t_K}^{t_{\rm f}}\|\ehat\va(v)\|_\infty\,dv+
 \sup_{t_K\leq v<t_{\rm f}}(t_{\rm f}-v)\|\ehat\va(v)\|_\infty
 \leq 2(t_{\rm f}-t_K)\|\ehat\va(t_K)\|_\infty+
 2\int_{t_K}^{t_{\rm f}}(t_{\rm f}-u)\|\ehat\vb(u)\|_\infty\,du.
\ee
\ese
It follows that $(t_{\rm f}-u)\|\ehat A(u)\|_\infty$ is integrable, since the term with $\ehat\va$ is bounded after weighting by $C\|\vS(u)\|_\infty$. The identity $\del_t((\ehat P)P^{-1})=P(\ehat A)P^{-1}$ and the same integration in the opposite order give $\int_{t_K}^{t_{\rm f}}\|\ehat P(v)\|_\infty\,dv<\infty$. This proves~\eqref{eq:kasner-integral} without a bound on any higher derivative.

\begin{proof}
\noindent{\bf 1.} \emph{The mixed components.}
We integrate $\del_t\va=\vb$, $\del_tP=PA$ and $\del_tP^{-1}=-AP^{-1}$ at fixed spatial points. By~\eqref{eq:kasner-integral} the exponents stay bounded, $\|A\|_\infty$ is integrable and both frame matrices stay bounded. Thus $g$ ranges in a compact subset of the positive definite matrices. With $D=\widehat\nabla$ the connection of $g_{\ehat}$, the reconstruction in~\autoref{subsec:two-restart} gives
\be
 \mathfrak m(u)\coloneqq 1+\|(\hache\vK^\sharp)(u)\|_\infty+\|Dg(u)\|_\infty\in L^1(t_K,t_{\rm f}).
\ee
Here and below we contract repeated tensor indices. Since $\del_t g=-2\hache\vK$, the bound on $\hache\vK^\sharp$ also controls the time variation of $g$ in $L^\infty$.

The nonlinear counterparts of the divergence-trace correction and the modified spatial gradient are given by
\bse
\be
 \widehat Z_j=\hache g^{ab}(D_a g_{bj}-D_j g_{ab}),\qquad
 \widehat F_{ki}{}^j=g^{jp}\big(\tfrac12\hache D_k g_{ip}-g_{k(i}\widehat Z_{p)}\big).
\ee
The contractions in~\eqref{eq:two-recovery}, after lowering $j$, recover $Dg$ from $\widehat F$ since $n\geq3$. In~\eqref{Einstein-evol-ADM} the derivative of $g^{-1}$ cancels the term in $\vK\circ\vK$ and $\del_t\hache=-\hache^2\Tr_g\vK$ cancels the trace term. We obtain
\be
 \del_t(\hache\vK_i{}^j)=g^{jp}\big(\hache^2(\Ric_g)_{ip}-\hache\nabla_i\nabla_p\hache\big).
\ee
\ese
To identify its second derivatives we use $D_i\log\hache=g^{ab}D_i g_{ab}/2$. Up to terms quadratic in $Dg$ and the curvature of the fixed metric, the expression in parentheses is
\bse
\be
 -\tfrac12\hache^2g^{k\ell}D_\ell D_k g_{ip}+\hache D_{(i}\widehat Z_{p)} .
\ee
In $\del_t\widehat Z_j$ the derivatives of $\vK$ occur in $-2\hache^2g^{ab}(D_a\vK_{bj}-D_j\vK_{ab})$. The momentum constraint~\eqref{Einstein-constr-ADM} replaces this difference by products of $\vK$ and $Dg$. Hence, suppressing the mixed indices, we have
\bel{eq:kasner-mixed}
 \del_t(\hache\vK^\sharp)+\hache g^{k\ell}D_\ell\widehat F_k=Q_1,\qquad
 \del_t\widehat F_k+\hache D_k(\hache\vK^\sharp)=Q_{2,k}.
\ee
\ese
With coefficients depending smoothly on $x,g$, the first source consists of a bounded curvature term and products of two $Dg$ factors, and the second consists of products of $\hache\vK^\sharp$ and $Dg$.

\vskip.2cm
\noindent{\bf 2.} \emph{Recovery at the highest order.}
Let $E^2$ be one plus the sum of the squared integral norms of $D^j(\hache\vK^\sharp,\widehat F)$ through $j=N$, contracting the first index of $\widehat F$ with $g^{-1}$ and all other indices with the fixed metric. We divide $[t_K,t_{\rm f})$ into intervals $[l,r)$ on each of which $\int_l^r \mathfrak m\,du\leq\delta$, with at most $1+\delta^{-1}\int_{t_K}^{t_{\rm f}} \mathfrak m\,du$ intervals. For $l\leq u<r$ we prove that
\bse
\be
 X(u)\coloneqq 1+\|g(u)\|_{H^{N+1}}+\|(\hache\vK^\sharp)(u)\|_{H^N}\leq C\big(E(u)+X(l)\big).
\ee
In $D^N\widehat F$ we invert the coefficient of $D^{N+1}g$ by the two contractions above. The remaining products contain factors $D^{k_i}g$ of positive orders with $\sum_i k_i\leq N+1$, and at least two factors at total order $N+1$. By Step~1, $h=g(u)-g(l)$ satisfies $\|h\|_\infty\leq C\delta$ on $\Mcal_u\subseteq\Mcal_l$, while $\|h\|_{H^{N+1}}\leq X(u)+X(l)$.

In the differentiated factors we write $g(u)=g(l)+h$ and apply~\eqref{interpol-Lp} with fractions $k_i/(N+1)$. A product of $k\geq2$ derivatives of $h$ of total order $N+1$ costs at most $C\delta^{k-1}(X(u)+X(l))$ in $L^2$. In every other remainder the sum $\gamma$ of the fractions on $h$ is less than one. The factors from $g(l)$ have sum of fractions at most $1-\gamma$, so the bound is
\be
 C X(l)^{1-\gamma}(X(u)+X(l))^\gamma
 \leq \epsilon X(u)+C_\epsilon X(l).
\ee
\ese
Here $N$ is fixed. The radii are bounded below up to the finite endpoint and $\prod_i F_{N+1,k_i}\leq(\widehat C_4(N+1))^{N+1}$. We first choose $\delta$ and then $\epsilon$ small enough, depending on $N$ but independent of $l$, to absorb all terms containing $X(u)$. The number of intervals remains finite by~\eqref{eq:kasner-integral}. Conversely $E(l)\leq C X(l)$ by the same interpolation applied to $g(l)$.

\vskip.2cm
\noindent{\bf 3.} \emph{An integrable coefficient in the energy estimate.}
We commute up to $N$ fixed derivatives in~\eqref{eq:kasner-mixed}. Outside the two leading terms we expand $\widehat F$ in terms of $Dg$. Each product contains factors $D^{k_i}g$, $k_i\geq1$, and at most one factor $D^{\nu}(\hache\vK^\sharp)$. Writing $q=1$ if this factor occurs and $q=\nu=0$ otherwise, we have
\bse
\be
 \sum_i k_i+q(\nu+1)\leq N+2,\qquad \sum_i(k_i-1)+q\nu\leq N .
\ee
Indeed at least one derivative strikes the coefficient in the commutators with the leading terms. Commuting fixed covariant derivatives introduces only fixed curvature and lower orders.

We estimate each product by $C \mathfrak m X$ in $L^2$. We work in fixed components, including the lower orders from the fixed connection. Since $\mathfrak m\leq C X$ by uniform Sobolev embedding, the lower-order terms in the interpolation inequalities obey the same bounds. In~\eqref{interpol-Lp} we first use fractions $k_i/(N+1)$ for $g$ and $\nu/N$ for $\hache\vK^\sharp$, including the endpoints. If the sum is at most one, H\"older's inequality gives the bound since only $\hache\vK^\sharp$ costs $\mathfrak m$ at order zero. Otherwise we interpolate the bounds for $D^{k_i}g$ with those obtained from $Dg$ at fractions $(k_i-1)/N$. By the second inequality we can stop when the sum of the fractions is one. Each decrease of a fraction by $d$ increases the power of $\mathfrak m$ by $(N+1)d$. Its resulting power is therefore
\be
 q(1-\nu/N)+(N+1)\Big(\sum_i\frac{k_i}{N+1}+\frac{q\nu}{N}-1\Big)
 =\sum_i k_i+q(\nu+1)-(N+1)\leq1 .
\ee
The two leading terms cancel upon integration by parts up to the flux and a derivative of $\hache g^{k\ell}$. The lateral flux has favorable sign since the normal speeds are $0,\pm\hache|\xi|_g$ for a spatial conormal $\xi$. Derivatives of the contractions and of the flux coefficients cost at most $C \mathfrak m$. With the regularization of~\autoref{prop:two-restart} at finite regularity, Step~2 gives
\be
 \del_t\big(E^2+X(l)^2\big)\leq C \mathfrak m\big(E^2+X(l)^2\big).
\ee
\ese
Gronwall's inequality gives $X(u)\leq C X(l)$ on each interval. Iterating over the bounded number of intervals gives~\eqref{eq:finite-lie}, since $\vK$ is recovered algebraically from $\hache\vK^\sharp$ and $g$.

\vskip.2cm
\noindent{\bf 4.} \emph{The two primitives.}
Sobolev embedding and the triangular decomposition now bound $\ehat\vb,\ehat\vS,\ehat\va$ uniformly. Writing $m(u)=\max_{i<j}\|e^{2\va^i-2\va^j}(u)\|_{L^\infty(\Mcal_u)}$, we obtain
\be
 \|P(\ehat A)P^{-1}\|_\infty
 \leq C m(u)\big(\|\ehat\vS\|_\infty+\|\vS\|_\infty\|\ehat\va\|_\infty\big)
 \leq C_{N,t_{\rm f}} m(u).
\ee
Since $\va^j-\va^i$ is a sum of nonnegative symmetry wall heights for $i<j$, we have $m(u)\leq1$. Integrating on $\Mcal_v\subseteq\Mcal_u$ for $t_K\leq u\leq v$ gives both estimates and hence~\eqref{eq:finite-primitives}.
\end{proof}

\section{Weighted energies and recovery of higher derivatives}
\label{sec:linear-higher-order-estimates}

\subsection{Velocity derivatives and the increasing cutoff}

\label{subsec:admitted-velocity}
\label{subsec:common-strategy}

\paragraph{Spatial derivatives at fixed times.}
When $\Kmax$ increases at the exit from a bounce, the previous pointwise estimates leave a range of spatial derivatives uncontrolled. We recover these derivatives from the weighted energy just before the exit (\autoref{prop:exit-orders} below). We propagate each velocity derivative from the first selected time at which it is controlled (\autoref{prop:admitted-velocity} below). Propositions~\ref{prop:variation-exponential} and~\ref{prop:auxiliary-reference} below estimate the energy of a first variation at an exponentially decreasing radius and at an auxiliary radius, respectively. We then bound all five contributions to the energy~\eqref{eq:rolling-Gevrey-energy-correct} of the nonlinear solution in~\autoref{prop:five-energy} below, uniformly in the truncation order $N$. At the radius $2R_2(t)$, \autoref{prop:velocity-input} below then bounds the spatial derivatives $\ehat_l(\vb)$ at free times by a constant times one plus the number of reflections.

We differentiate on the whole ball at reference times held fixed. In~\autoref{prop:rolling-transverse-velocity} the differentiated Hamiltonian constraint controls the transverse component, while the bound for the longitudinal component contains the factor $1+q_j$ after $q_j$ complete reflections. We retain the ordered products in~\autoref{thm:rolling-gevrey-velocity} as the cutoff increases.

\paragraph{The interval for each derivative.}
At time $t$ fix the free times $v_0,\ldots,v_m$ of~\autoref{prop:rolling-transverse-velocity}, including every exit up to $t$. Work on $\Mcal_t$ at radius $R>0$. For $X=\ehat_l(\vb)$ or $\vb'$ use the right trace $K_j=\Kmax(v_j)-1$. We propagate $\ehat_I X$ up to $v_j$ for $|I|\leq K_{j-1}$. For $K_{j-1}<|I|\leq K_j$ we use its value at $v_j$ directly, without applying the preceding reflections.

Write $\|f\|_k=\|f\|_{G^\infty_{s,R|k}(\Mcal_t)}$ and $[f]_{k,R}$ for the contribution of its spatial derivatives of order $k$~\eqref{eq:pointwise-order-block}. As in~\autoref{subsec:global-velocity-gevrey}, we collect the initial data, newly available orders, transport defects and differentiated constraint in
\bel{eq:admitted-input}
\begin{aligned}
 &\mathcal A_{\rm cut}(X)=\|X(v_0)\|_{K_0}
 +\sum_{j=1}^m(1+q_j)\sum_{k=K_{j-1}+1}^{K_j}[X(v_j)]_{k,R}\\
 &\qquad+\sum_{j=1}^m(1+q_j)\|X(v_j)-R_jX(v_{j-1})\|_{K_{j-1}}
 +\sum_{j=0}^m(1+q_j)\|d_j^{-1}\|_\infty\,\|G(\vb,X)(v_j)\|_{K_j}.
\end{aligned}
\ee
Here $R_j$ denotes the reflection or the identity and $d_j=G(-V,\vb(v_j))$. For the last sum we use the differentiated Hamiltonian constraint before estimating the products. In particular no derivative falls on $d_j^{-1}$.

\Needspace{4\baselineskip}
\begin{proposition}[Velocity derivatives with an increasing cutoff]\label{prop:admitted-velocity}
Assume the rolling and squeezing hypotheses of~\autoref{thm:rolling-gevrey-velocity} and take $0\leq K_0\leq\cdots\leq K_m$. With $\mathcal A_{\rm cut}(\ehat\vb)=\max_{1\leq l\leq n}\mathcal A_{\rm cut}(\ehat_l(\vb))$ and the weighted inverse speed $\Lambda$ defined in~\eqref{eq:rolling-derivative-factor}, one has for $X=\ehat_l(\vb)$ and $X=\vb'$
\bel{eq:admitted-velocity}
 \max_{0\leq j\leq m}\frac{\|X(v_j)\|_{K_j}}{1+q_j}
 \leq C \mathcal A_{\rm cut}(X)\sum_{\nu=0}^{K_m}\frac{1}{(\nu!)^{s-1}}\,(CR\Lambda \mathcal A_{\rm cut}(\ehat\vb))^\nu,
\ee
where $C$ depends only on the dimension.
\end{proposition}

\begin{proof}
For each multi-index $I$ of length $k$ we apply~\autoref{prop:rolling-transverse-velocity} to the sequence equal to $\ehat_I X(v_j)$ when $k\leq K_j$ and zero otherwise. When a derivative first enters the estimate, its preceding value is zero, unless the derivative was already included at the initial time. Its contribution to $E$ in~\autoref{prop:rolling-transverse-velocity} is therefore exactly the corresponding entrance term. At every later selected time the defect is $\ehat_I(X(v_j)-R_jX(v_{j-1}))$, since the selected times and the matrices are fixed.

Whenever this order is included, both factors in each mixed term of the differentiated pairing are present. Indeed their orders as derivatives of $\ehat_l(\vb)$ and $X$ are $p,q\geq0$ with $p+q=k-1$. Thus we can bound their pairing by~\eqref{eq:rolling-mixed-pairing} for the two sequences extended by zero. At an earlier free time the pairing with the order-$k$ sequence vanishes and we use no product expansion there. In the scalar input we likewise keep $\ehat_I G(\vb,X)$ only when the order is included.

Taking the square sum over multi-indices and then summing in $k$, the triangle inequality bounds the resulting input by $\mathcal A_{\rm cut}(X)$. The coefficient of the mixed terms is still bounded by $R k^{1-s}$ by~\eqref{eq:rolling-gevrey-shift}. The recurrence in the proof of~\autoref{thm:rolling-gevrey-velocity} therefore holds for these sequences with the same constants. At each substitution the order decreases strictly, giving the factor $(\nu!)^{1-s}$ after $\nu$ substitutions. This proves~\eqref{eq:admitted-velocity}.
\end{proof}

\paragraph{Additional spatial derivatives when the cutoff increases.}
Let $R_j^*=R_\infty(v_j)\geq R$ and $K_j>K_{j-1}$. By removing the last index from each multi-index we obtain
\bel{eq:admission-cost}
 \sum_{k=K_{j-1}+1}^{K_j}[\ehat_l(\vb)(v_j)]_{k,R}
 \leq \frac{(K_j+1)^s}{R_j^*}
 \sum_{k=K_{j-1}+2}^{K_j+1}[\vb(v_j)]_{k,R_j^*}.
\ee
For $\vb'$ we use the entry term in~\eqref{eq:admitted-input} directly, with no derivative shift. Suppose the sums of the additional spatial derivative terms for $\vb$ and $\vb'/\varepsilon$ at $R_j^*$ are bounded by $C e^{-cK_{j-1}}$ at late jumps and
\be
 \log\big((1+q_j)(K_j+1)^s(1+1/R_j^*)\big)=o(K_{j-1}).
\ee
Then the total entrance cost is bounded independently of $m$, since the old cutoff takes distinct integer values at its strict increases. This argument leaves the errors on a passage to be estimated only for the spatial derivatives already controlled at its entrance. A final incomplete bounce contributes through the local estimates of~\autoref{sec:pointwise-estimates} without a further entrance cost.

\paragraph{Positions, shear, torsion and frame.}
We also start each of these derivatives at its own exit. We split $[t_0,t]$ at every entrance and exit, retaining the last partial interval. We restrict all fields to the spatial ball $\Mcal_t$ and use the Gevrey radius $R$ chosen at time $t$.

\begin{lemma}[Integration from the first selected time at which a derivative is available]\label{lem:admitted-integral}
Let $f$ be a component of $\va,\vS,\vT,P-\Id,P^{-1}-\Id$ or its first variation. Set $k(v)=\Kmax(v)$ for the solution and $k(v)=\Kmax(v)-1$ for the variation. On each interval $[l,u]$ take the localized expression $f^{\loc}$ of~\autoref{sec:pointwise-estimates} or its variation, using $f^{\loc}=f$ on a Kasner epoch and for the position. With the local expression evaluated from within each interval, one has
\bel{eq:admitted-integral}
\begin{aligned}
 \|f(t)\|_{k(t)}
 &\leq \|f(t_0)\|_{k(t_0)}
  +\sum_{t_0<t_{\rm e}\leq t}\ \sum_{j=k(t_{\rm e}^-)+1}^{k(t_{\rm e})}[f(t_{\rm e})]_{j,R}\\
 &\quad+\sum_{[l,u]}\Bigl(\int_l^u\|\del_v f^{\loc}(v)\|_{k(l)}\,dv
  +\|(f-f^{\loc})(u)-(f-f^{\loc})(l)\|_{k(l)}\Bigr),
\end{aligned}
\ee
where $t_{\rm e}$ ranges over exits at which the cutoff $\Kmax$ increases.
\end{lemma}
\begin{proof}
For each multi-index of length $j$ we integrate from $t_0$ if $j\leq k(t_0)$ and otherwise from the first exit $t_{\rm e}$ with $k(t_{\rm e})\geq j$. On $[l,u]$ only orders $j\leq k(l)$ enter. The original component has matching traces, so its increments telescope even when the localized expression changes. We split each increment into the integral of $\del_v f^{\loc}$ and the displayed difference at the endpoints. The square sum over multi-indices followed by the sum over $j$ gives~\eqref{eq:admitted-integral}. The domain restriction is valid by nesting, and all differentiations are at fixed times.
\end{proof}

\subsection{Recovery of spatial derivatives when the cutoff increases}

\label{subsec:commuted-equations}
\label{subsec:exit-orders}

\paragraph{Spatial derivatives of the sources.}
In the fixed frame of~\autoref{sec:Sobolev} we have $[\del_t,\ehat_I]=0$. We distribute the $j$ indices of $I$ among $m$ factors in their original order.

For $j_1+\cdots+j_m=j$ we obtain
\be
 \frac{R^j}{(j!)^s}\frac{j!}{j_1!\cdots j_m!}
 =\binom{j}{j_1,\ldots,j_m}^{1-s}
 \prod_{\nu=1}^m\frac{R^{j_\nu}}{(j_\nu!)^s}.
\ee
For each distribution the square sum over multi-indices factors. The same coefficient occurs in the linearization, where we vary one factor at a time. We use~\eqref{eq:relative-gevrey-exponential-summed} for the wall brackets and~\eqref{eq:energy-evolution-commutators} for the commutators, with $\vL'/\vL=-\vaptot$.

For the velocity we use~\autoref{thm:rolling-gevrey-velocity} at fixed times. For the positions, shear, torsion and frame we use~\autoref{prop:joined} and~\autoref{subsec:linearized-integrated-STe}, with the logarithmic correction in~\eqref{eq:relative-frozen-speed}. A gravitational bounce requires $\mathcal D_i{}^j(d_1)$ and a symmetry bounce requires a spatial derivative of $\del_t\ve^{\loc}$ in the torsion equation. For each index $l$ we have
\be
 \|\ehat_l f\|_{G^\infty_{s,R|K}}
 \leq\frac{(K+1)^s}{R}\|f\|_{G^\infty_{s,R|K+1}}.
\ee
A source requiring reference derivatives through $K+2$ thus needs them through $K+3$ after differentiation. We apply Sobolev embedding only to spatial derivatives beyond the cutoff and to those added at an exit.

For the two sums on the second line of~\eqref{eq:admitted-input} this leaves a fixed number of extra derivatives at each passage, even if $\Kmax(t)-\Kmax(v_j)$ is large. We keep the factorial weights at the order of the source. When Sobolev embedding is required, we apply it to the already differentiated factor.

\paragraph{Removing the exponential weights.}
For each component in~\eqref{eq:rolling-Gevrey-energy-correct}, write $f$ for the unweighted quantity and $\varphi(t,x)$ for the logarithm of its weight. In the order of the five contributions, the values of this scalar function are
\bel{eq:individual-energy-logs}
 0,\qquad \va^i-\va^j,\qquad \va^i+\va^j-\va^k-\vatot,\qquad
 \va^i-\vatot,\qquad\va^i+\va^j-\va^k-\vatot .
\ee
Thus the velocity is unweighted. For the last two contributions, $f$ is a component of $\ve_i(\va)$ or $\ve_i(P)$. To avoid the loss $r^{-j}$ in~\eqref{eq:wall-spatial-cost}, we apply Sobolev embedding after differentiation, at a fixed cost in derivatives. We must pass from $g=e^\varphi f$ in the energy to $e^\varphi\ehat_I f$ in the equations. We keep a highest-order factor in $L^2$ and use~\eqref{eq:energy-high-pair} for each further factor above the cutoff.

 \begin{lemma}[Weighted derivatives at the energy radius]\label{prop:inverse-all-orders}
On a regular ball $D_r$, let $g=e^\varphi f$, $m_{\rm Sob}=1+\lfloor n/2\rfloor$, $m_{\rm Sob}-1\leq K\leq N$ and $1<\gamma<\log4$. One sets
\be
 D=C_{n,s,\gamma}\,r^{-n/2}(1+r/R_2)^{m_{\rm Sob}} e^{-\gamma(s-1)(K+1)},\qquad
 A=\|\varphi\|_{\dot{G}^\infty_{s,R_2|K}}+D\|\varphi\|_{G^2_{s,R_2|N}} .
\ee
With the fixed geometry included in the constant, one has
\bel{eq:inverse-all-orders}
 \|(e^\varphi\ehat_I f)_I\|_{s,R_2|N}
 \leq e^A\Big(\|g\|_{G^2_{s,R_2|N}}+\|\varphi\|_{G^2_{s,R_2|N}}\big(\|g\|_{G^\infty_{s,R_2|K}}+D\|g\|_{G^2_{s,R_2|N}}\big)\Big).
\ee
The same estimate holds for a linearized entry $f$ with the reference weight kept fixed.
\end{lemma}

\begin{proof}
We expand $e^\varphi\ehat_I(e^{-\varphi}g)$. With $m$ positive orders on copies of $\varphi$ and one nonnegative order on $g$, the weighted coefficient in absolute value is the multinomial above to the power $1-s$, divided by $m!$ for the ordering of the $m$ blocks. We put $g$ in $L^2$ if all orders are at most $K$, and otherwise a factor of largest order, choosing the first in case of a tie.

We adjoin the remaining blocks successively to the largest. Each order $k>K$ contributes at least $\binom{2k}{k}$ to the multinomial, and $k+m_{\rm Sob}\leq2k\leq N$. For such factors $v$, scaled Sobolev embedding gives
\be
 \sum_{K<k\leq N/2}\binom{2k}{k}^{1-s}
 \frac{R_2^k}{(k!)^s}\Big(\sum_{|I|=k}\|\ehat_I v\|_\infty^2\Big)^{1/2}
 \leq D\|v\|_{G^2_{s,R_2|N}} .
\ee
Indeed, a shift $0\leq l\leq m_{\rm Sob}$ costs at most $(r/R_2)^l(k+m_{\rm Sob})^{ls}$ after the volume factor. We use $\binom{2k}{k}\geq4^k/(2k+1)$ and Cauchy--Schwarz in $k$, absorbing the polynomial since $\gamma<\log4$. We now drop the ordering restrictions and apply Young's inequality with one square sum. When this sum falls on $g$ we obtain the coefficient $A^m/m!$. When it falls on one of the $m$ copies of $\varphi$ we obtain $m A^{m-1}/m!$ times the last parenthesis in~\eqref{eq:inverse-all-orders}. Summing in $m$ proves the estimate.
\end{proof}

For the five terms in~\eqref{eq:rolling-Gevrey-energy-correct} we use the weight ratios and shifts computed at the end of~\autoref{sec:calculus-rolling}. By~\eqref{eq:inverse-all-orders} only one factor requires the highest orders in $L^2$. If $R_2\leq R_\infty$ and $K\leq\Kmax$, the first term in $A$ is at most $(n+3)\Xi_{\va}R_2/R_\infty$. For the second, we use $\del_t\va=\vb$, the nesting of the balls and the fact that $R_2$ is nonincreasing to obtain
\be
 \|\va(t)\|_{G^2_{s,R_2(t)|N}}
 \leq\|\va(\underline t)\|_{G^2_{s,R_2(\underline t)|N}}
 +\int_{\underline t}^t\mathcal E_{s,R_2(v)|N}(v;U)^{1/2}\,dv .
\ee

The same bound holds for $\va',\vb'$ with $U'$. For $K=\Kmax-d$ with fixed $d$, the velocity and radius conditions of~\autoref{prop:velocity-cutoff} control $D$ times one energy factor, also after integration if the past supremum is bounded by the current envelope times a polynomial. A single high derivative of $\varphi$ multiplies the low norm of $g$ in~\eqref{eq:inverse-all-orders}. Recovering $\ehat_I f$ costs $\|e^{-\varphi}\|_\infty$, with no factor $r^{-|I|}$.

For a polynomial energy radius and $\sqrt{2+t}\lesssim\Kmax(t)$, the volume alone costs $e^{o(\Kmax)}$. Indeed, integrating the prescribed radius~\eqref{mathringR-3-value} over $[t,t+1]$ gives $\log^+(1/r)\leq C+(n-1)\hsub(t+1)=o(\sqrt{2+t})$ by the rates of~\autoref{sec:linear-objectives}. Thus for $K=\Kmax-d$ with fixed $d$ the multiplier $D$ is at most $e^{-c\Kmax}$ at late times for every $c<\gamma(s-1)$, uniformly in $N$.

\paragraph{Pointwise estimates for spatial derivatives of orders $l$ through $k$.}
On $D_r$ we compare the pointwise and energy radii $R_\infty,R_2$. At radius $R$ we set
\bel{eq:pointwise-order-block}
 [f]_{j,R}=\frac{R^j}{(j!)^s}\Big(\sum_{|I|=j}\|\ehat_I f\|_{L^\infty(D_r)}^2\Big)^{1/2}.
\ee
{At an exit we apply the following lemma to the additional orders of each component, with the shifts specified in~\autoref{prop:exit-orders} below.} A differentiated source may require orders through $K+3$. For a single high order the gain in~\eqref{eq:energy-high-pair} is unavailable.

\begin{lemma}[Pointwise bounds from the weighted energy for a range of spatial derivatives]\label{lem:missing-orders}
For $0\leq l\leq k$, $m_{\rm Sob}=1+\lfloor n/2\rfloor$ and $N\geq k+m_{\rm Sob}$, one has
\bel{eq:missing-orders}
 \sum_{j=l}^k[f]_{j,R_\infty}\leq C r^{-n/2}
 \Big(\sum_{j=l}^k (R_\infty/R_2)^{2j}\big(1+(r/R_2)(j+m_{\rm Sob})^s\big)^{2m_{\rm Sob}}\Big)^{1/2}
 \|f\|_{G^2_{s,R_2|N}} .
\ee
\end{lemma}

\begin{proof}
We apply~\autoref{lem:Sobolev-embedding} to each ordered derivative. At shift $\nu\leq m_{\rm Sob}$ the ratio of weights, including $r^{\nu}$, is at most $(R_\infty/R_2)^j(r/R_2)^{\nu}(j+m_{\rm Sob})^{s\nu}$. Summing squares over the multi-indices and applying Cauchy--Schwarz in $j$ proves the bound, since each integral order occurs at most $m_{\rm Sob}+1$ times.
\end{proof}

\paragraph{The normal component at a Kasner start.}
At $t_b=t_{2q}$ set $R_b=R_\infty(t_b)$ and $k=\Kmax(t_b)$. The relative normal velocity condition~\eqref{eq:incoming-log-speed} gives the first estimate below. For the second we also use~\eqref{eq:incoming-linear-speed}. With $D_s$ as in~\eqref{eq:incoming-Ds} we obtain
\be
 \|w_A\cdot\vb(t_b)\|_{G^\infty_{s,R_b|k}}\leq e^{\sqrt n D_s}\|w_A\cdot\vb(t_b)\|_\infty,\qquad \|w_A\cdot\vb'(t_b)\|_{G^\infty_{s,R_b|k-1}}\leq\frac{C_{\rm in}\varepsilon}{R_b}e^{\sqrt n D_s}\|w_A\cdot\vb(t_b)\|_\infty.
\ee
We exponentiate the bound on $\log|w_A\cdot\vb(t_b)|$ following~\autoref{lem:incoming-log-speed} with $K=k-1$, restore the constant sign of $w_A\cdot\vb(t_b)$ on the ball and multiply by the ratio in~\eqref{eq:incoming-linear-speed}. This avoids the change of radius for the normal component. We treat $P_A\vb$ separately.

The lower bound on $|C_A|$ in~\eqref{eq:rolling-strengthened} concerns the wall coefficient. Transport of the relative velocity to the entrance uses the two errors in~\eqref{eq:relative-kasner-end}.

To control the exponential in~\autoref{prop:zpi-rolling} on $[t_b,t_i]$ we take $H_0=\inf\hsub$, $A_0=\max(1,\sup\Xi_{\va})$ and $R_b^*=\inf R_\infty$. Under the pointwise bounds of~\autoref{sec:pointwise-estimates}, including $\|\va(t_i)\|_{G^\infty_{s,R_b^*|K}}\leq A_0$, both exponential tests hold at the radius
\be
 R=c_{n,s}R_b^*\min(1,H_0^s/A_0).
\ee
Indeed, $\inf(w_A\cdot\va(t_i))\geq H_0/4$ and each summand with at least one derivative gains a factor of at least $R/R_b^*$. We now check the duration and denominator estimates for~\eqref{eq:mu-relative-bound} under~\autoref{prop:finite-passage} and the relative normal velocity condition~\eqref{eq:incoming-log-speed}. At every observation time $t$ in the passage we have $t-t_b\lesssim t_b^2$. If the bounce is complete,~\eqref{eq:normal-velocity-on-initial-ball} therefore gives $\inf|w_A\cdot\vb(t_b)|\gtrsim\hsub(t_i)/t_b^2$ for late $t_b$, under the hypotheses of that estimate.

For the rates~\eqref{eq:rates-ridge}, as soon as the reference height falls to $\hsub(t_i)/6$, the entrance estimate~\eqref{eq:entry-free-time} gives $\inf_{\Mcal_{t_b}}|w_A\cdot\vb(t_b)|\gtrsim\fsub(\vatot(t_b,x_*))/(t_i-t_b)$ by the same oscillation estimate. Until then the wall height on the ball is at least $\hsub(t_i)/6$ up to a rapidly decreasing spatial error. We can integrate the force without dividing by the normal velocity.

For general rates we consider an interrupted bounce and set $d=t-t_i>0$ and $h=\hsub(t_i)/4$. For late $t_b$, the comparison in~\autoref{lem:standard-to-pointwise-rolling} and~\autoref{lem:rolling-wall-separation} give the spatial fluctuation estimate~\eqref{equa-spa-flucta}. Thus~\autoref{lem:rolling-wall-separation} bounds all inactive heights from below by $\hsub/4$ on the spatial ball at each time reached during the bounce, and all heights by the same lower bound on the preceding Kasner epoch. Thus, for each fixed $m$,~\eqref{eq:relative-wall-remainders} and the polynomial coefficient bounds give
\bse
\be
 \|w_A\cdot(\vb(t_i)-\vb(t_b))\|_\infty+\int_{t_i}^t\|\mathfrak r(v)\|_\infty\,dv
 \lesssim_m t_b^{-m}\leq\frac{h}{4d}
\ee
for sufficiently late $t_b$ and $m>2$, where $\mathfrak r$ is the scalar normal remainder. The alternative in~\autoref{sec:pointwise-estimates} now applies on $\Mcal_t$. If $\sup|w_A\cdot\vb(t_b)|\leq h/(4d)$, the height stays above $h/2$ and we estimate the active force directly. Otherwise~\eqref{eq:incoming-log-speed} gives
\be
 \|1/(w_A\cdot\vb(t_b))\|_{L^\infty(\Mcal_t)}
 \leq\frac{4d}{h}\exp\Big(2\sqrt n\,C_{\rm in}\frac{r(t)}{R_b}\Big)
 \lesssim\frac{t_b^2}{\hsub(t_i)} .
\ee
\ese
Here $R_b^{-1}$ grows at most polynomially. This proves the required polynomial control wherever we divide by the normal velocity. The differentiated estimates still use the indicated source bounds through $K+2$ for a variation and $K+3$ for a spatial derivative. In~\autoref{prop:joined} we estimate each source at its insertion time and take the minimum of the admissible radii over the history.

For a late interrupted passage the last division also admits a direct justification. The oscillation of $w_A\cdot\vb(t_b)$ on $\Mcal_{t_b}$ is rapidly decreasing by~\eqref{mathringR-3-value} and the order-two bounds. Since $d\lesssim t_b^2$, it is at most $h/(8d)$. Thus in the second alternative the infimum on the whole initial ball is at least $h/(8d)$, independently of any relative derivative estimate.

\paragraph{Choice of the auxiliary energy radius.}

Even a bounded ratio in~\eqref{eq:missing-orders} can make $(R_\infty/R_2)^j$ grow exponentially in $j$. Before each exit we therefore vary the radius and the overall weight of an auxiliary integral norm separately.

We keep $\Kmax$ of~\autoref{sec:linear-objectives}. For $0<\theta<1$, {$\sigma>0$} and a positive, nonincreasing, piecewise $C^1$ radius $R_\infty$ with one-sided traces we set
 \bel{eq:exit-weights}
 \omega_j(t)=e^{\sigma(j-\theta\Kmax(t))}\frac{R_\infty(t)^j}{(j!)^s},
 \qquad
 \|f\|_{\omega,N}^2=\sum_{j=0}^N\omega_j^2\sum_{|I|=j}\|\ehat_I f\|_2^2 .
\ee
 For an indexed family $(H_I)$ we replace $\ehat_I f$ by $H_I$. This norm equals the integral norm at $e^\sigma R_\infty$ times $e^{-\sigma\theta\Kmax}$. We choose $e^\sigma R_\infty(t_0)<R_0$. At an exit $t_{\rm e}$, with $K_-=\Kmax(t_{\rm e}^-)$ and $K_+=\Kmax(t_{\rm e})$, we have
\be
 \frac{\omega_j(t_{\rm e})}{\omega_j(t_{\rm e}^-)}
 =e^{-\sigma\theta(K_+-K_-)}
 \Big(\frac{R_\infty(t_{\rm e})}{R_\infty(t_{\rm e}^-)}\Big)^j\leq1 .
\ee
{The upper bound $\sigma<(s-1)\log4$ will be used in the nonlinear product estimates. Recovery at an exit only requires $\sigma>0$. By~\eqref{eq:basic-differential-orders}, the pointwise estimates stop one order earlier for $\vS,\vT,\vb$ than for $\va,P,P^{-1}$. The first variation in~\autoref{thm:rolling-linear-stability} costs one further order in both groups. We use the common trace on the exit ball and the integral estimate obtained before increasing $\Kmax$.}

\begin{proposition}[Pointwise recovery of the additional spatial derivatives at an exit]\label{prop:exit-orders}
At an exit $t_{\rm e}$ with $K_+>K_-$, {let $f$ be a component of the solution or its first variation, with matching traces on the exit ball of radius $r$. Set $d=0$ for $\va,P,P^{-1}$ and $d=1$ for $\vS,\vT,\vb$, adding one to $d$ for a variation. Assume $K_-\geq d$.} For $m_{\rm Sob}=1+\lfloor n/2\rfloor$, $N\geq K_+-d+m_{\rm Sob}$ and $R_-=R_\infty(t_{\rm e}^-)$, one has
\bel{eq:exit-tail}
 \sum_{j=K_-+1-d}^{K_+-d}[f(t_{\rm e})]_{j,R_\infty(t_{\rm e})}
 \leq C_{\sigma,s,n}\,r^{-n/2}\Big(1+\frac r{R_-}(K_-+m_{\rm Sob}+1)^s\Big)^{m_{\rm Sob}}
 e^{-\sigma(1-\theta)K_-}\|f(t_{\rm e}^-)\|_{\omega,N}.
\ee
The constant includes the geometry and is independent of the jump. Fixed shifts of either endpoint change only the constant and the required truncation.
\end{proposition}

\begin{proof}
We apply~\autoref{lem:missing-orders} at $e^\sigma R_-$ and $R_\infty(t_{\rm e})$. By~\eqref{eq:exit-weights} the factor at $j=K_-+1-d+m$ is at most $e^{-\sigma(j-\theta K_-)}$. The polynomial grows by at most $(1+m)^{m_{\rm Sob}s}$ relative to the one displayed. {Since $d\leq2$, the shift costs at most $e^\sigma$ relative to $e^{-\sigma(1-\theta)K_-}$. We may therefore sum} $e^{-2\sigma m}(1+m)^{2m_{\rm Sob}s}$ over $m\geq0$.
\end{proof}

\paragraph{Growth allowed before the exit.}
For the target amplitude $M_f(t_{\rm e})>0$, including the size of a nonzero variation, suppose uniformly in the truncations and components that
\bel{eq:exit-growth}
 \limsup_{t_{\rm e}\to\infty}\frac1{K_-}
 \log^+\Big(\frac{r^{-n/2}(1+r/R_-)^{m_{\rm Sob}}\|f(t_{\rm e}^-)\|_{\omega,N}}{M_f(t_{\rm e})}\Big)
 \leq \kappa_{\rm ex}<(s-1)\log4
\ee
If $\kappa_{\rm ex}<\sigma(1-\theta)$, the additional spatial derivatives contribute at most $C e^{-cK_-}M_f(t_{\rm e})$. With the old sum bounded by $M_f(t_{\rm e})$ this leaves a strict margin below $2M_f(t_{\rm e})$ at late exits. When $\kappa_{\rm ex}$ is independent of both parameters we first choose $\kappa_{\rm ex}<\sigma<(s-1)\log4$, then take $\theta>0$ small.

In particular, under the velocity criterion~\eqref{eq:cutoff-velocity-test} and the polynomial radius and volume assumptions of~\autoref{prop:velocity-cutoff}, it suffices to obtain
\be
 \|f(t_{\rm e}^-)\|_{\omega,N}\leq C M_f(t_{\rm e})\,(2+t_{\rm e})^m e^{\Cen a_*(t_{\rm e})}
\ee
Indeed, for $\underline t=t_{2q}$ and $t_{\rm e}=t_{2q+2}$ we have $K_-=\Cen\deltab \underline t/(s-1)+\Obig(1)$. The proof of~\autoref{prop:velocity-cutoff} yields $a_*(t_{\rm e})\leq(\log4-\epsilon)\deltab \underline t$, $t_{\rm e}\lesssim \underline t^2$ and $\log^+(1/r)=o(\underline t)$. A different growth coefficient $C_*$ is admissible if $\limsup C_*a_*(t_{\rm e})/(\Cen\deltab \underline t)<\log4$.

\subsection{Energy of the linearized solution}

\label{subsec:exit-propagation}
\label{subsec:reference-growth}
\paragraph{Energy across an exit.}
We apply~\autoref{lem:truncated-energy-inequality} at $e^\sigma R_\infty$ with the factor $e^{-2\sigma\theta\Kmax}$. Writing $y_j^2=\omega_j^2\sum_{|I|=j}\|\ehat_I Y\|_2^2$, we obtain between consecutive comparison times
\bel{eq:exit-balance}
 \frac12\del_t\|Y\|_{\omega,N}^2-\frac{\dot R_\infty}{R_\infty}\sum_{j=1}^N j\,y_j^2\leq C_{\rm lin}\beta\|Y\|_{\omega,N}^2+\sum_{j=0}^N\omega_j^2\!\sum_{|I|=j}\langle\ehat_I Y,\ehat_I S+\mathfrak C_I\rangle_{L^2}.
\ee
The lateral flux is favorable and the squared norm cannot increase at an exit.

\paragraph{Time differentiation of the solution.}
We use the time derivative of the solution as a variation, with no incoming condition. If $R_2(t_0)<R_0$, the cost of a fixed shift of $\nu$ derivatives in the initial weights is bounded by $\sup_{j\geq0}(R_2(t_0)/R_0)^j(j+\nu)^{s\nu}<\infty$. At finite Sobolev order we estimate the initial time derivative separately.

\begin{lemma}[Nonlinear energy estimate by time differentiation]\label{lem:time-recovery}
For a regular vacuum solution in a time-independent reference frame, $\del_t U$ satisfies the homogeneous linearized evolution equations and constraints in the interior. For each unweighted component $f$ and corresponding exponent $\varphi$ in~\eqref{eq:individual-energy-logs}, let $F$ denote the differentiated entry of $\va$ or $P$ when $f=\ve_i(F)$. If $R_2$ is nonincreasing, one has
\be
\aligned
 \mathcal E_{s,R_2(t)|N}(t;U)^{1/2}
 &\leq\mathcal E_{s,R_2(\underline t)|N}(\underline t;U)^{1/2}
 +\int_{\underline t}^t\mathcal E_{s,R_2(v)|N}(v;\del_t U)^{1/2}\,dv\\
 &\quad+\int_{\underline t}^t
 \Big(\sum_f\|e^\varphi\big((\del_t\varphi)f+[\del_t,\ve_i]F\big)\|_{G^2_{s,R_2(v)|N}}^2\Big)^{1/2}\,dv,
\endaligned
\ee
where the commutator is omitted for the velocity, shear and torsion terms in~\eqref{eq:rolling-Gevrey-energy-correct}.
\end{lemma}

\begin{proof}
We differentiate the exact equations and constraints with respect to time at a fixed interior point. The gauge relation differentiates to $\del_t\vL/\vL=-\vbtot$. The prescribed rolling rates and the ball do not enter these equations. For the spatial derivatives of the exponents and the frame we have
\be
 \del_t(e^\varphi\ve_i F)=e^\varphi\ve_i(\del_t F)+e^\varphi\big((\del_t\varphi)\ve_i F+[\del_t,\ve_i]F\big).
\ee
The first term is the entry of the energy of the variation, with the differentiating field held fixed. The same product rule without the last term applies to the velocity, shear and torsion. We integrate on the spatial ball $\Mcal_t$, commute the fixed derivatives with the integral, and apply Minkowski's inequality using the earlier, larger radii and domains.
\end{proof}

\paragraph{Derivatives of the coefficients.}
For $R=R_\infty$, the block $D_q^\infty$ of~\autoref{sec:energy} with $q$ derivatives on a coefficient and $j-q$ on $Y$ carries the factor
\bel{eq:exit-binomial}
 e^{\sigma q}\binom jq^{1-s},
\ee
with an additional factor $(j-q)/(q+1)$ for vector fields. To treat $q\leq j/2$ and later the nonlinear products, we fix an integer $J\geq1$ and set
\bel{eq:old-block-test}
 \chi_k=e^{\sigma k}\binom{\max(J,k)+k}{k}^{1-s},\qquad
 [f]_k=[f]_{k,R}\quad\text{as in~\eqref{eq:pointwise-order-block}}.
\ee
Starting with a largest block of size at least $J$, we adjoin the remaining blocks successively. A block of size $k$ costs at most $\chi_k$ relative to its weight at $R$, since the preceding total is at least $\max(J,k)$. The weights $\chi_kR^k/(k!)^s$ also satisfy the product inequality. Indeed, for a product of total order $j$ we can start with $\max(J,j)$ auxiliary indices and adjoin all the blocks.

\begin{lemma}[Sum of the weighted spatial derivatives of a composite coefficient]\label{lem:exit-small-factor}
Let $K=\Kmax(t)$, $2+t\lesssim K^2$ and $J=\lceil\sqrt K/2\rceil$. For $1\leq q\leq K-2$, suppose $D_q^\infty\lesssim(2+t)^p$, $p\geq0$, with $D_q^\infty\lesssim(2+t)^{-2}$ for $q<m$ and a fixed integer $m>8(p+2)/(s-1)$. Then one has
\be
 \sum_{q=1}^{K-2}\sup_{j\geq\max(\sqrt K,2q)}e^{\sigma q}\binom jq^{1-s}D_q^\infty
 \leq\sum_{q=1}^{K-2}\chi_q D_q^\infty\lesssim(2+t)^{-2}.
\ee
\end{lemma}

\begin{proof}
We have $j-q\geq\max(J,q)$. The terms with $q<m$ satisfy the bound directly. For $m\leq q\leq\sqrt J$ we use $\binom{J+q}q\geq J^{q/2}$ and $J\gtrsim(2+t)^{1/4}$. The sum is at most $C(2+t)^p\sum_{q\geq m}(C_\sigma(2+t)^{-(s-1)/8})^q$ at late times. For $q>\sqrt J$ we use $\binom{2q}q\geq4^q/(2q+1)$ and $\sigma<(s-1)\log4$. The resulting exponential decay in $q\gtrsim(2+t)^{1/8}$ absorbs any fixed power of $2+t$.
\end{proof}

For exponentials and inverses we first estimate the argument. By~\autoref{lem:energy-coefficient-structure} we need at most two derivatives of $\va$ and one of $\vb,\vS,\vT$ and the frame, besides the fixed structure coefficients. Their blocks through $K-2$ are polynomial by~\eqref{std-rolling-high} for polynomial $K$ and $R^{-1}$. We use the product rule, the nonpositive exponents and $\vbtot^{-1}\lesssim2+t$. For fixed derivatives bounded by $C(2+t)^{p_2}$ independently of the radius, $R\lesssim(2+t)^{-p_2-p_0-p_1-2}$ suffices for the next condition.

\begin{corollary}[Smallness of a composite coefficient from finitely many derivatives]\label{cor:exit-analytic}
For $D=H(F)$ with $\|H^{(l)}\|/l!\leq C(2+t)^{p_0}(C(2+t)^{p_1})^l$, $l\geq1$, assume $F_k^\infty\lesssim(2+t)^{p_2}$ through $K-2$, with $p_i\geq0$. The conclusion of~\autoref{lem:exit-small-factor} holds at late times if, for a fixed integer $m>8(p_0+p_1+p_2+2)/(s-1)$, one has
\be
 \max_{1\leq k<m} F_k^\infty\lesssim(2+t)^{-p_0-p_1-2}.
\ee
\end{corollary}

\begin{proof}
The proof of~\autoref{lem:exit-small-factor} gives $\sum_{k=1}^{K-2}\chi_k F_k^\infty\lesssim(2+t)^{-p_0-p_1-2}$. By the product inequality for~\eqref{eq:old-block-test}, the ordered partition formula bounds the positive sum for $D$ by
\be
 C(2+t)^{p_0}\sum_{l\geq1}\Big(C(2+t)^{p_1}\sum_{k=1}^{K-2}\chi_k F_k^\infty\Big)^l\lesssim(2+t)^{-2}.\qedhere
\ee
\end{proof}

\paragraph{Absorption of the commutators and change of variables.}
For $j\geq\sqrt K$ the matrix terms with $q\leq j/2$ cost $C(2+t)^{-2}\|Y\|_{\omega,N}^2$ by Cauchy--Schwarz. For vector fields, $j-q\leq\sqrt{j(j-q)}$ gives the cost $(C_0^\infty+C(2+t)^{-2})\sum j y_j^2$ as in~\eqref{eq:energy-radius-cost}. Under~\autoref{prop:independent-growth} the first coefficient is exponentially small, so $-\dot R/R\geq c/(2+t)$ suffices at late times. For $j<\sqrt K$ we may use the integral estimates at $R_2$ whenever available. The ratio of weights is at most $\exp(-\sigma\theta K+\sqrt K(\sigma+\log^+(R/R_2)))$, exponentially small for polynomial $R/R_2$.

For the family of products $P_I$ in~\eqref{eq:energy-high-pair} with both orders above $K-d$ and fixed $d$, conversion at $e^\sigma R$ of two inputs and one output gives
\be
 \|(P_I)\|_{\omega,N}\leq C r^{-n/2}(1+r/R)^{m_{\rm Sob}} e^{-\gamma(s-1)(K-d+1)+\sigma\theta K}
 \|f\|_{\omega,N}\|g\|_{\omega,N}.
\ee
We take $\max(1,\sigma/(s-1))<\gamma<\log4$. Since $\gamma(s-1)-\sigma\theta>\sigma(1-\theta)$, the strict growth test~\eqref{eq:exit-growth} allows one further integral factor of the same growth and polynomial amplitude.

We collect $\ehat_I S$ and the remaining commutators in $\mathcal R_I$. Since the matrix error is integrable and the jump factors telescope, from a sufficiently late $t_*$ we obtain
\be
 \|Y(t)\|_{\omega,N}\leq C e^{C_{\rm lin}\int_{t_*}^t\beta}\|Y(t_*)\|_{\omega,N} + C\!\int_{t_*}^t e^{C_{\rm lin}\int_v^t\beta-\sigma\theta(\Kmax(t)-\Kmax(v))} \|(\mathcal R_I(v))_I\|_{\omega,N}\,dv .
\ee

For a variation, including the time derivative in~\autoref{lem:time-recovery}, we write $(\vS',\vT',\va',\vb',P',(P^{-1})')=LY$ using the formulas for the weighted variations in terms of $Y$ in~\autoref{lem:energy-stable-conversion}, removing the weights and including the terms for $(P^{-1})'=-P^{-1}P'P^{-1}$ in $L$ before commuting the fixed derivatives. Thus
\be
 \|U'\|_{\omega,N}\leq\|L\|_\infty\|Y\|_{\omega,N}
 +\|([\ehat_I,L]Y)_I\|_{\omega,N}.
\ee
For the nonlinear solution the commutation of $\ehat_I$ with $\del_t$, nesting and nonincrease of every $\omega_j$ give
\be
 \|U(t)\|_{\omega,N}\leq\|U(\underline t)\|_{\omega,N}
 +\int_{\underline t}^t\|\del_v U(v)\|_{\omega,N}\,dv ,
\ee
where each norm uses its own time. In the growth test~\eqref{eq:exit-growth} we include both the time integral and any exponential cost of conversion.

\paragraph{Estimates from the reference energy.}
We now use the reference energy at $R_{\rm en}$ to choose the radius for the linearized solution.

Fix $m_{\rm Sob}=1+\lfloor n/2\rfloor$ and $K=\Kmax(t)$. We work at sufficiently late times under the geometric and rate hypotheses of~\autoref{prop:independent-growth}, with the reference pointwise bounds through $K$ at a radius at least $c(2+t)^{-p}$. We assume $K\to\infty$, $\log t=o(K)$ and
\bel{eq:reference-input}
 a_*+\log^+(1/r)+\log^+(1/R_{\rm en})\leq A K,\qquad
 \mathcal E_{s,R_{\rm en}|N+m_{\rm Sob}+2}(t;U)^{1/2}\leq C e^{A K}.
\ee
We fix $A$ and assume bounded Gevrey norms of the structure coefficients at a fixed positive radius. Under~\autoref{prop:velocity-cutoff}, this allows the exponential radius of~\autoref{thm:rolling-linear-stability}.

\begin{lemma}[Reference coefficients above the pointwise cutoff]\label{lem:reference-all}
There exist $P,c_1>0$ independent of $N,K$ such that, with $\rho_1=c_1\min((2+t)^{-P},R_{\rm en})$, one has for $0<R\leq\rho_1$
\be
 \sum_{q=1}^N B_q^\infty+\sum_{q=0}^{N-1} C_q^\infty
 \lesssim(2+t)^{-2},\qquad
 \|L\|_{G^\infty_{s,R|N}}\lesssim (2+t)^m e^{\sigma_{\rm cv} a_*}
\ee
for fixed $m,\sigma_{\rm cv}$, where all blocks are evaluated at $R$ and $U'=LY$ as above.
\end{lemma}

\begin{proof}
\bse
Let $g=e^\varphi f$ be a weighted component in the energy~\eqref{eq:rolling-Gevrey-energy-correct}. For each multi-index $I$ we form $e^{-\varphi}\ehat_I g$, with the inverse weight outside the derivative. We first bound the sum
\be
 \sum_{j=0}^{N+2}\frac{z^j}{(j!)^s}
 \Big(\sum_{|I|=j}\|e^{-\varphi}\ehat_I g\|_\infty^2\Big)^{1/2}
 \leq C(2+t)^{m_0},\qquad z=c_2\min((2+t)^{-p-3},R_{\rm en}).
\ee
For $j<K$ we expand by the product rule. The exponentials cancel before we take suprema. The positive derivatives of $\varphi$ have summed norm $\lesssim(z(2+t)^p)(2+t)$, so the exponential series is bounded. The factor $f$ involves at most one fixed derivative and products with the frame. The shift costs at most $C(2+t)^p\sup_{j\geq0}(j+1)^s2^{-j}$.

For $K\leq j\leq N+2$ we instead use $\|e^{-\varphi}\|_\infty\leq C e^{\sigma_{\rm cv,0}a_*}$ by causality. By~\autoref{lem:missing-orders} the contribution is bounded by
\be
 C e^{\sigma_{\rm cv,0}a_*+AK} r^{-n/2}(1+r/R_{\rm en})^{m_{\rm Sob}}
 \Big(\sum_{j\geq K}c_2^{2j}(j+m_{\rm Sob})^{2m_{\rm Sob}s}\Big)^{1/2}.
\ee
The prefactor is at most $Ce^{C_1K}$ by~\eqref{eq:reference-input} and the upper bound on $r$. We take $2c_2<e^{-C_1}$.

\ese
\bse
Write $F$ for the exponents and the frame matrix. To recover $\ehat_l F$ we multiply the unweighted directional derivatives in the last two contributions to~\eqref{eq:rolling-Gevrey-energy-correct} by the inverse frame. At a point $x$ we differentiate the identity
\be
 f(y)=e^{\varphi(x)-\varphi(y)}\big(e^{-\varphi(x)}g(y)\big)
\ee
in $y$ and set $y=x$. The preceding estimate applies to the second factor, for each multi-index with the supremum taken after evaluation. The first factor costs at most $\exp(C\|F\|_{\dot{G}^\infty_{s,z'|j}})$ through order $j$ at any $z'\leq z$. The inverse frame costs a bounded geometric series whenever $\|F\|_{\dot{G}^\infty_{s,z'|j}}\leq c_3$, with $c_3$ small by~\eqref{std-rolling-zero}. Splitting off the last index therefore gives
\be
 \|F\|_{\dot{G}^\infty_{s,z'|j+1}}\leq C z'(2+t)^{m_0}
 \quad\text{if}\quad \|F\|_{\dot{G}^\infty_{s,z'|j}}\leq c_3 .
\ee
Taking $z'=\min(z,c_4(2+t)^{-m_0-1})$ with $c_4$ sufficiently small closes the induction from $j=0$ through $N+1$. The same product formula recovers the shear and torsion through $N+2$, and the velocity is already unweighted.

Thus all basic entries have polynomial bounds through $N+2$ at $z'$. For a shift $d\leq2$, use the original pointwise bounds at radius at most $c(2+t)^{-p}/2$ through $j+d=K-1$ for $\vS,\vT,\vb$ and $j+d=K$ for $\va,P,P^{-1}$. Beyond the corresponding order the cost at radius $\delta z'$ is at most
\be
 (z')^{-d}(j+2)^{ds}\delta^j\leq C
\ee
for a sufficiently small fixed $\delta>0$, since $\log^+(1/z')\leq AK+o(K)$ and $j\geq K-2$. This proves polynomial bounds for the shifted entries through $N$, even for exponentially small $R_{\rm en}$.

Below $K-2$ we now reduce the polynomial radius, and from $K-2$ onwards we decrease $\delta$ by a fixed factor. This makes the positive sums $\Obig((2+t)^{-M})$ for any prescribed $M$ at $c_1\min((2+t)^{-P},R_{\rm en})$. In~\autoref{lem:energy-coefficient-structure} the corresponding sum for $B$ costs only a polynomial, by $\vbtot^{-1}\lesssim2+t$, the nonpositive exponents and the fixed Gevrey bounds. Each term of $C$ keeps the factor $e^{-\hsub}$. We take $M$ larger than the polynomial degrees plus two. For $L$ the inverse weights cost at most $Ce^{\sigma_{\rm cv}a_*}$ by the comparison of the two energies at the endpoints in~\autoref{prop:independent-growth}.
\ese
\end{proof}

\paragraph{The energy of a variation at an exponential radius.}
For a prescribed reference satisfying~\eqref{eq:linear-ref-input} we first recover the coefficients above the pointwise cutoff. This step starts at an exponential radius and reduces it further. The subsequent absorption in~\eqref{eq:ibis-balance} cannot recover a larger radius. For references satisfying~\eqref{eq:five-energy}, Step~1 of~\autoref{prop:linear-polynomial-impulses} below starts instead at a polynomial radius.

\begin{proposition}[Weighted energy of a variation on a prescribed development]\label{prop:variation-exponential}

Let $3\leq n\leq9$. Assume the oscillatory reference hypotheses of~\autoref{subsec:stability-statement}, in particular the pointwise Gevrey bounds~\eqref{std-rolling-high} and the reference energy bound~\eqref{eq:linear-ref-input}. For a solution $(\vS',\vT',\va',\vb',P')$ of the linearized vacuum equations and constraints in the same gauge, with initial size $\varepsilon$ as in that theorem, one has
\bel{eq:variation-exponential}
 \sup_{N\geq0}\mathcal E_{s,R_{\rm en}|N}(t;U')^{1/2}
 \leq C\varepsilon e^{2Ca_*(t)},\qquad R_{\rm en}(t)=C^{-1}e^{-Ca_*(t)} .
\ee
The constant depends only on the quantitative reference bounds, the initial geometry, $s$ and $R_0$. No condition on the incoming velocity of the variation is needed for this estimate.
\end{proposition}
\phantomsection\label{rates:use:13469}

\begin{proof}
\noindent{\bf 1.} \emph{The cost of recovering the reference fields.}
Set $H_\beta(t)=1+\int_{t_0}^t\beta(v)\,dv$, with $\beta=\sup_{\Mcal_t}\vbtot$. The oscillation estimate in the proof of~\autoref{cor:linear-energy-uniform} gives $H_\beta=a_*+\Obig(1)$. By~\autoref{prop:ann-radial}, $\vatot\geq\rho\gtrsim\sqrt{2+t}$ at late times. Integrating the radius formula~\eqref{mathringR-3-value} over $[t,t+1]$ and using $\hsub\log t\lesssim\sqrt t$, we obtain $\log^+(1/r)\lesssim H_\beta$.

For each weighted entry $g=e^\varphi f$ in~\eqref{eq:rolling-Gevrey-energy-correct}, apply~\autoref{lem:missing-orders} from order zero at half the radius in~\eqref{eq:linear-ref-input}. The series of squared coefficients is bounded by $C(1+r/R_{{\rm en},0})^{2m_{\rm Sob}}$, $m_{\rm Sob}=1+\lfloor n/2\rfloor$. Hence
\be
 \|g\|_{G^\infty_{s,R_{{\rm en},0}/2}}\leq C e^{C H_\beta}.
\ee
The inverse weights are bounded pointwise by $e^{CH_\beta}$ since $|\va|\leq\vatot$. To remove them, use the pointwise product formula in the proof of~\autoref{lem:reference-all}. More explicitly, let $F$ consist of the exponents and the frame matrix. If its positive sum through order $j$ at $z\leq R_{{\rm en},0}/2$ is smaller than a fixed constant, the exponential series for the positive derivatives and the geometric series for the inverse frame are bounded. The last two contributions to the energy~\eqref{eq:rolling-Gevrey-energy-correct} then bound the full sum for $\ehat F$ through $j$ by $Ce^{CH_\beta}$. Splitting off one derivative gives $\|F\|_{\dot{G}^\infty_{s,z|j+1}}\leq Cz e^{CH_\beta}$. Taking $z=c e^{-D H_\beta}$ with $D$ sufficiently large closes this induction from $j=0$. The first three contributions control the velocity, shear and torsion. At $z/2$ two additional derivatives cost at most $C_s z^{-2}$, so all these shifted sums are still bounded by $Ce^{CH_\beta}$.

\vskip.2cm
\noindent{\bf 2.} \emph{Absorption at every order.}
Reducing the radius to $z_1=c_1 e^{-D_1 H_\beta}$ multiplies every positive sum just obtained by at most $2z_1/z$. Thus we can make these sums smaller than $e^{-M H_\beta}$ for any fixed $M$. By~\autoref{lem:energy-coefficient-structure} the coefficients involve only these shifts, products, exponential weights and $\vbtot^{-1}\lesssim2+t$. For $\vbtot^{-1}$ we sum the geometric series after division by the value at the point. For an exponential we keep its value there outside the series. We choose $M$ larger than the fixed exponential costs. In the notation of~\eqref{eq:energy-radius-cost} we obtain
\bse
\be
 \sum_{q\geq1}(B_q^\infty+C_q^\infty)\leq C(2+t)^{-2},\qquad
 C_0^\infty\leq C(2+t)^m e^{-\hsub}.
\ee
The last bound follows from the factor $e^{\va^i-\vatot}$ in $X_i$ and the polynomial first derivatives. The same product estimates in the identities of~\autoref{lem:energy-stable-conversion} bound the full multiplier sums for both changes of variables by $Ce^{CH_\beta}$.

Choose $d(t)=C((2+t)^{-2}+(2+t)^m e^{-\hsub})$ dominating the vector field cost and take $R=z_1\exp(-\int_{t_0}^t d(v)\,dv)$, with $c_1$ small enough that $R(t_0)\leq R_0/2$. Then $-\dot R/R\geq d$ and $\int_{t_0}^\infty d<\infty$. Applying~\eqref{eq:energy-radius-cost} through the entire truncation in~\eqref{eq:linear-summed-energy}, with vanishing prescribed source, gives
\be
 \frac12\del_t\|Y\|_{G^2_{s,R|N}}^2
 \leq (C\beta+C(2+t)^{-2})\|Y\|_{G^2_{s,R|N}}^2 .
\ee
\ese
Here $Y$ denotes the unknown of the symmetric system. For the zeroth-order coefficient, the wall heights give $M\leq1$ in~\eqref{eq:energy-scale-small}. Since $\Phi_{2,0}$ grows at most polynomially, $\hsub\gtrsim(2+t)^\eta$ and the bound on $\vbtot^{-1}$ following~\eqref{eq:rates-ridge} gives $\inf_{\Mcal_t}\vbtot\gtrsim(2+t)^{-1}$, the left-hand side is $o((\inf_{\Mcal_t}\vbtot)^2)$. On the fixed initial interval we may enlarge $C$ by the polynomial coefficient bounds and the positive lower bound for $\vbtot$. The initial passage to $Y$ costs at most $C\varepsilon$ by the definition of the initial norm. Integration and passage back to the weighted variations at $t$ bound the full family in~\eqref{eq:linear-energy-STabLe-estimate} by $C\varepsilon e^{CH_\beta}$, uniformly in $N$. Since $R\geq c e^{-D_1 H_\beta}$, increasing the constant in~\eqref{eq:variation-exponential} proves the result.
\end{proof}

\paragraph{Growth and radius of the variation.}
We now sum the commutator for any fixed $\sigma>0$, as in~\autoref{prop:exit-orders}.

\begin{proposition}[Auxiliary energy of a linearized solution]\label{prop:auxiliary-reference}
Under the geometric and pointwise hypotheses of~\autoref{lem:reference-all}, the energy bound~\eqref{eq:reference-input} and the integrated bound of~\autoref{cor:linear-energy-uniform}, let $U'$ solve the homogeneous linearized system on a late interval starting at $t_*$. Suppose that $e^\sigma R_\infty\leq\rho_1$ throughout, with $R_\infty$ nonincreasing and $-\dot R_\infty/R_\infty\geq c/(2+t)$ between successive changes of cutoff. Then for $0<\theta<1$ one has
\bel{eq:auxiliary-reference}
 \|U'(t)\|_{\omega,N}
 \leq C(2+t)^m e^{(\sigma_{\rm cv}+C_{\rm lin})a_*(t)-\sigma\theta\Kmax(t)}
 \|Y(t_*)\|_{G^2_{s,e^\sigma R_\infty(t_*)|N}} .
\ee
The constant is independent of the truncation and the number and sizes of the jumps.
\end{proposition}

\begin{proof}
At $e^\sigma R_\infty$ we use~\autoref{lem:reference-all} in the commutator estimate~\eqref{eq:energy-radius-cost} with coefficient cutoff $N$. The radius term absorbs $C(2+t)^{-2}J_N(Y)^2$ for $t_*$ sufficiently large. The matrix cost $C(2+t)^{-2}$ is integrable. The ordinary integral norm decreases at the changes of cutoff for fixed data, so integration gives
\be
 \|Y(t)\|_{G^2_{s,e^\sigma R_\infty(t)|N}}
 \leq C\exp\Big(C_{\rm lin}\int_{t_*}^t\beta(v)\,dv\Big)
 \|Y(t_*)\|_{G^2_{s,e^\sigma R_\infty(t_*)|N}} .
\ee
We use $\int_{t_*}^t\beta\leq a_*(t)+C$, multiply by $L$ using the mixed product estimate at the same radius and restore $e^{-\sigma\theta\Kmax(t)}$. This proves~\eqref{eq:auxiliary-reference}.
\end{proof}

For polynomially bounded $R_\infty^{-1}$, $\log^+(1/r)=o(K_-)$, initial norms bounded by $C\varepsilon$ uniformly in $N$ and target amplitudes at least $\varepsilon(2+t)^{-m'}$, the contributions of the additional spatial derivatives of the variation are exponentially small relative to their targets provided
\be
 \limsup_{t_{\rm e}\to\infty}\frac{(\sigma_{\rm cv}+C_{\rm lin})a_*(t_{\rm e})}{K_-}<\sigma .
\ee
Inserting~\eqref{eq:auxiliary-reference} at $t_{\rm e}^-$ in~\eqref{eq:exit-tail} gives the factor $e^{-\sigma K_-}$. We use $N\geq K_++m_{\rm Sob}$ and the reference energy through $N+m_{\rm Sob}+2$. By~\autoref{prop:velocity-cutoff} it suffices to take $\sigma>(\sigma_{\rm cv}+C_{\rm lin})(s-1)\log4/\Cen$. For $R_{\rm en}\geq c(2+t)^{-p'}$ a small multiple of $(2+t)^{-\max(P,p',1)}$ then suffices for the variation. In particular, suppose the reference satisfies~\eqref{std-rolling-en} with $R_2\geq c(2+t)^{-p'}$ and $a_*+\log^+(1/r)\leq A K$ throughout the preceding intervals, including the left traces. Since $\log t=o(K)$, taking $R_{\rm en}=R_2$ gives~\eqref{eq:reference-input} after increasing $A$. We first fix $\sigma$ as above and then take the prefactor in the radius of the variation at most $c_1 e^{-\sigma}\min(1,c)$ to ensure $e^\sigma R_\infty\leq\rho_1$. This choice still requires the incoming bounds at the radius used for the variation.

An exponential lower bound on $R_{\rm en}$ alone gives no polynomial radius. For the nonlinear problem this argument would require $e^\sigma R_\infty\leq c_1R_2$ with $c_1<1$ and $R_2\leq R_\infty$. We therefore estimate the nonlinear system directly.

\subsection{Nonlinear energy in a transported frame}

\label{subsec:nonlinear-exit}
\label{subsec:fixed-cut-orders}
\paragraph{Evolution in a transported frame.}
To avoid the second derivatives of the metric in the commuted linearized system, we evolve the spatial connection. We transport an orthonormal frame by $\mathcal D_t E_i=0$, starting from the orthonormal Iwasawa frame at $t_*$. We still take all high derivatives in $\ehat$. Summing repeated frame indices, we set
\be
 P_{ij}=\hache\vK(E_i,E_j),\qquad G_{ijk}=\hache g(\nabla_{E_i}E_j,E_k),\qquad
 X_i=\hache E_i,\qquad H_j=G_{kjk}+X_j\log\hache .
\ee
Here $G$ is skew in its last two indices.

\begin{lemma}[Evolution of the spatial derivatives in a transported orthonormal frame]\label{lem:transported-energy}
In the billiard-time gauge the vacuum evolution equations and momentum constraint give the following principal terms, with the quadratic remainders specified below:
\bel{eq:transported-energy}
 \del_t P_{ij}=X_kG_{(ij)k}-X_{(i}H_{j)},\qquad
 \del_t G_{ijk}=X_kP_{ij}-X_jP_{ik},\qquad
 \del_t H_j=-X_kP_{kj}.
\ee
The principal matrices are symmetric for $|P|^2+\frac12|G|^2+|H|^2$ and have norm at most one in every unit direction. Moreover $\del_t X_i=(P_{ij}-\delta_{ij}\Tr P)X_j$.
\end{lemma}

\begin{proof}
Since $\del_t E_i=P_{ij}E_j$ and $\del_t\log\hache=-\Tr P$, we obtain the equation for $X_i$. In $\hache^2\operatorname{Ric}_{ij}$ the differentiated terms are $X_kG_{ijk}-X_iG_{kjk}$. Adding the contribution $-X_iX_j\log\hache$ of the Hessian of the lapse and symmetrizing gives the first line. The variation of the connection in~\autoref{lem:linear-energy-symmetric} contributes $-X_iP_{jk}-X_jP_{ik}+X_kP_{ij}$. Differentiating $E_j$ in $\nabla_{E_i}E_j$ cancels the first term. In $\del_t G_{kjk}$ the momentum constraint cancels $X_kP_{kj}-X_j\Tr P$ to leading order. Applying it again to $\del_t(X_j\log\hache)$ gives the last line. All remaining terms are quadratic since $X_j\log\hache=H_j-G_{kjk}$ and the frame brackets are differences of connection coefficients.

For a unit direction $\xi$ the last two operators map $P$ to $(\xi_k P_{ij}-\xi_j P_{ik},-\xi_kP_{kj})$. The squared norm of this pair is $|P|^2-|P\xi|^2+|P\xi|^2$. The first operator is its adjoint on symmetric tensors. This proves symmetry and the flux bound, including on the original spacelike lateral boundary.

To compute the remainders, write $U_j=G_{kjk}$ and $\ell_j=H_j-U_j=X_j\log\hache$ in this calculation. With the convention that the remainders are added on the right of~\eqref{eq:transported-energy}, we obtain
\bse
\be
 Q^P_{ij}=\operatorname{sym}_{ij}\big(\ell_i U_j+G_{ijm}U_m-G_{kjm}G_{imk}-(G_{kim}-G_{ikm})G_{mjk}\big).
\ee
Indeed, the term $-\ell_kG_{ijk}$ from differentiating the connection weight cancels $G_{ijk}\ell_k$ from the negative Hessian of the lapse. In the time derivative of $G$, the terms involving the derivative of the frame cancel $X_iP_{jk}$ from the variation of the connection with the opposite sign. The remaining products give
\be
 Q^G_{ijk}=(P_{im}-\Tr P\delta_{im})G_{mjk}+G_{jim}P_{mk}-G_{kim}P_{mj}
                  +(G_{jkm}-G_{kjm})P_{im}.
\ee
Finally, $\del_t\ell_j=(P_{jm}-\Tr P\delta_{jm})\ell_m-X_j\Tr P$. The momentum constraint gives $X_kP_{kj}-X_j\Tr P=G_{kkm}P_{mj}+G_{kjm}P_{km}+\ell_kP_{kj}-\ell_j\Tr P$. Adding the trace of the connection equation, we obtain
\be
 Q^H_j=Q^G_{kjk}+(P_{jm}-\Tr P\delta_{jm})\ell_m
       +2(G_{kkm}P_{mj}+G_{kjm}P_{km}+\ell_kP_{kj}-\ell_j\Tr P).\qedhere
\ee
\ese
\end{proof}

\paragraph{Return to the Iwasawa frame.}
We write $O$ for the matrix of the orthonormal Iwasawa frame $e^{\va^j}\ve_j$ in $E$, and $M$ for the matrix of the $\ve_j$ in $\ehat$. We set $D=O^{\mathsf T}PO$ and $h(t)=\int_{t_*}^t\beta(v)\,dv$. For $i<j$ we put $u_{ij}=e^{\va^i-\va^j}$ and $v_{ij}=V_{ij}^{-1}e^{\va^j-\va^i-2h}$, with $V_{ij}=\|e^{\va^j(t_*)-\va^i(t_*)}\|_\infty$. Let $\Omega$ be skew and $A$ strictly upper triangular, with $\Omega_{ij}=D_{ij}$ and $A_{ij}=2u_{ij}D_{ij}$ for $i<j$. By~\eqref{STab-expr}, without summation over $i,j$, we have
\be
\aligned
 &\del_t O=O\Omega,\qquad \del_t M=M A,\qquad \del_t M^{-1}=-A M^{-1},\qquad \del_t\va^i=D_{ii},\\
 &\del_t u_{ij}=(D_{ii}-D_{jj})u_{ij},\qquad \del_t v_{ij}=(D_{jj}-D_{ii}-2\beta)v_{ij}.
\endaligned
\ee
Indeed the time derivative of the orthonormal Iwasawa frame has upper triangular matrix with diagonal $D_{ii}$ and upper entries $2D_{ij}$. Subtracting $D$ gives $\Omega$. The wall inequalities give $u_{ij}\leq1$ and $|D_{ii}|\leq\beta$ gives $v_{ij}\leq1$. We write $X_i=x_i^l\ehat_l$, fix an integer $d>0$ and set
\bel{eq:direct-array}
 Z=\Big(P,G,H,(2+t)^d x,\frac{(O,M,M^{-1},u,v)}{2+t},\frac{\va}{(2+t)^2}\Big).
\ee
Let $F(t,Z)$ denote the polynomial right-hand side after removal of the symmetric spatial derivatives. If $|G|+|H|\lesssim\beta+(2+t)^{-1}$ and $|x|\lesssim e^{-\hsub}$, then
\be
 \|\del_Z F\|\leq C(\beta+(2+t)^{-1}),\qquad
 \|\del_Z^l F\|\leq C(2+t)^{p_0}\quad(2\leq l\leq\deg F).
\ee
In the frame equations a derivative on $P$ costs $(2+t)^{-1}$ and one on a frame or exponential factor leaves a factor $P$. The equation for $(2+t)^d x$ contributes $d/(2+t)$ and $(2+t)^d x$. The exponent $p_0$ is independent of the cutoff and the coefficient of $\beta$ is independent of $V_{ij}$.

With $K=\Kmax(t)$, $R=R_\infty$, $R_+=e^\sigma R$ and $0<\sigma<(s-1)\log4$, we use~\eqref{eq:old-block-test} for $J=\lfloor K^{1/4}\rfloor$. For $L=K-2$ we require
\bel{eq:direct-low}
 \sum_{k=1}^L \chi_k[Z]_k\leq(2+t)^{-p_0-3},\qquad
 \sum_{k=0}^{L-1}\chi_k[\ehat Z]_k\leq(2+t)^{d-3},\qquad
 \sum_{k=0}^{L-1}\chi_k[\ehat x]_k+\|x\|_\infty\leq(2+t)^{-3}.
\ee
Here $\ehat Z$ collects the first derivatives. On the left of an exit these sums use only the derivatives through the previous cutoff. The weight $\chi_0$ equals one and each $\chi_k$ is nonincreasing in $K$.

We can reduce each test to finitely many orders if the blocks before multiplication by $\chi_k$, divided by the corresponding right-hand side, are bounded by $C(2+t)^p$ for some fixed $p\geq0$. Indeed, if $2+t\lesssim K^2$, then $J\gtrsim(2+t)^{1/8}$. For any fixed integer $m>16p/(s-1)$ we obtain
\be
 (2+t)^p\sum_{k\geq m}\chi_k
 \leq (2+t)^p\sum_{m\leq k\leq\sqrt J}(C(2+t)^{-(s-1)/16})^k
     +(2+t)^p\sum_{k>\sqrt J}(2k+1)^{s-1}e^{-((s-1)\log4-\sigma)k}=o(1).
\ee
Here we used $\binom{J+k}k\geq J^{k/2}$ in the first sum and $\binom{2k}k\geq4^k/(2k+1)$ in the second. It therefore suffices to verify the tests through $k<m$ with a fixed strict margin, keeping $\|x\|_\infty$ in the last test.

We give a second way of verifying the lower-order tests in~\autoref{prop:velocity-input} below. It uses the original variables and distinguishes the radius at which the pointwise bounds are assumed from the one at which we estimate the errors.

\paragraph{Energy growth up to the next exit.}
We fix a finite time interval and take $N\geq\max K+m_{\rm Sob}+1$, where the maximum is over this interval and $m_{\rm Sob}=1+\lfloor n/2\rfloor$. We denote by $E_N$ the $G^2_{s,R_+|N}$ norm of~\eqref{eq:direct-array}, weighting the connection as in~\autoref{lem:transported-energy}.

\begin{proposition}[Nonlinear energy estimate up to the exit from a bounce]\label{prop:direct-exit}
Consider a vacuum solution in the billiard-time gauge on a pointed rolling development with the wall heights nonnegative, $\hsub\gtrsim(2+t)^\eta$ for some $\eta>0$ and a fixed Gevrey frame. Assume the rolling bounds~\eqref{std-rolling-zero} and~\eqref{std-rolling-high} through the current cutoff, the order-two hypotheses of~\autoref{lem:energy-scale}, and the tests~\eqref{eq:direct-low} on the preceding intervals. Suppose $|G|+|H|\lesssim\beta+(2+t)^{-1}$, $2+t\lesssim K^2$, $\log^+(1/r)=o(K)$ and $R$ is polynomially bounded below, sufficiently small for the fixed frame, nonincreasing with $-\dot R/R\geq c/(2+t)$ between successive changes of cutoff. There are constants $C_*,m$ independent of $N$ such that, for sufficiently late $t_*$ and $E_N(t_*)\leq1$, one has
\bel{eq:direct-growth}
 E_N(t)\leq C(2+t)^m \exp\big(C_*h(t)+C\sqrt K\log K\big)
\ee
provided $\limsup_{t\to\infty}(C_*+2)h(t)/K(t)<\sigma$, with the strict gap valid from $t_*$. At an exit $t_{\rm e}$ the contributions of the spatial derivatives of $U$ of orders $K_-+1,\ldots,K_+$ at $R(t_{\rm e})$ then have sum $\Obig(e^{-c'K_-})$ for some $c'>0$ independent of the jump size.
\end{proposition}

\begin{proof}
\noindent{\bf 1.} \emph{Products.}
We take $\mu<\sigma$ strictly above the growth rate in the hypothesis and assume in the bootstrap that $E_N\leq e^{\mu K}$. For $\max(1,\sigma/(s-1))<\gamma<\log4$, we use~\eqref{eq:energy-high-pair} to bound the cost in the sum of each block $k>L-1$ other than the largest by
\be
 C(2+t)^{m_1}r^{-n/2} e^{-\gamma(s-1)(K-2)} E_N
\ee
for some fixed $m_1$, even with one derivative shift or a fixed polynomial in $k$. Indeed the binomial is at least $4^k/(2k+1)$, $k\leq N/2$ and $k+m_{\rm Sob}+1\leq N$ for large $K$. This cost is exponentially small. Lower blocks use~\eqref{eq:direct-low}. For output $j\geq\sqrt K$ every product of fixed degree has a largest block of size at least $J$ at late times. Put it in the integral square sum. By Young's inequality all terms with two or more differentiated factors in $F$ cost at most $C(2+t)^{-2}E_N$. The terms with one differentiated factor are exactly $\del_Z F\,\ehat_I Z$. Indeed, at every positive order the terms with all derivatives assigned to a single slot of a monomial sum to its differential, including the multiplicity of repeated slots. For $j<\sqrt K$ the pointwise tests bound all the weighted blocks by $\exp(C\sqrt K\log K)$ since $\chi_k^{-1}\leq\exp(C k\log K)$ there. Thus the low output contribution is subexponential in $K$.

\vskip.2cm
\noindent{\bf 2.} \emph{Commutators with the spatial vector fields.}
In~\eqref{eq:energy-evolution-commutators} for $X_i=x_i^l\ehat_l$ we put $q$ derivatives on $C=\ehat x+x\widehat c$ and $l=j-q\geq1$ on the solution. For $q\leq l$ we have $l/(q+1)\leq\sqrt{jl}$. Through $q=L-1$ the weighted coefficient sum is $\Obig((2+t)^{-3})$ by~\eqref{eq:direct-low}. For larger $q\leq l$ we use Step~1 on $\ehat x$. Taking $R_+$ below half the fixed radius of the structure coefficients bounds the integral norm of $x\widehat c$ by $C(2+t)^{-d}E_N$.

For $q>l$ we put $q+1$ derivatives on $x$ in $L^2$ and $l-1$ on $\ehat Z$ in $L^\infty$. Since $(q+1)+(l-1)=j$, the radii cancel and we obtain
\be
 \binom j{q+1}\frac{((q+1)!)^s((l-1)!)^s}{(j!)^s}
 =\binom j{l-1}^{1-s}.
\ee
Thus the second test in~\eqref{eq:direct-low} gives $C(2+t)^{-3} E_N$ up to an exponentially small multiple of $E_N$. For $x\widehat c$ we use $l/(q+1)\leq1$ and the preceding integral bound. The low orders cost $\exp(C\sqrt K\log K)$. The last test bounds the divergence of $X_i$ in the reference volume by $C(2+t)^{-3}$. The radius derivative absorbs the terms with $\sqrt{jl}$ by~\eqref{eq:energy-radius-cost}, and the lateral flux has the favorable sign by~\autoref{lem:transported-energy}.

\vskip.2cm
\noindent{\bf 3.} \emph{Integration.}
The resulting inequality has the form
\be
 \del_t E_N\leq (C_*\beta+C/(2+t))E_N+\exp(C\sqrt K\log K).
\ee
Only the Jacobian at order zero contributes to $C_*\beta$. Regularizing at zeros of the norm and using the nonincrease of $E_N$ at the changes of cutoff, we integrate to obtain~\eqref{eq:direct-growth} since $K$ is nondecreasing. By the strict gap this improves the bootstrap bound to $\frac12 e^{\mu K}$ for a sufficiently late start, uniformly in $N$.

\vskip.2cm
\noindent{\bf 4.} \emph{Return to the original variables.}
The velocity entries are $D_{ii}$, the shear entries are $2V_{ij}e^{2h}v_{ij}D_{ij}$ for $i<j$, and we recover the torsion from the brackets of the columns of $M$ by applying $M^{-1}$. These products have bounded degree. For the derivative on $M$ we pass from total order $j$ to $j+1$, dropping the restriction on the position of that derivative, at cost $(j+1)^s/R_+$. Step~1 and the fixed Gevrey bounds therefore give $C(2+t)^{m_2}(1+j)^s e^{2h} E_N$ for each integral block at $t_{\rm e}^-$ with $K_--1\leq j\leq N-1$. Here $C$ includes $\max(1,\max_{i<j}V_{ij})$ for fixed $t_*$. By~\autoref{lem:missing-orders}, summing the remaining terms of the geometric series gives
\bse
\be
 C(2+t)^{m_3}r^{-n/2}
 \exp\big((C_*+2)h+C\sqrt{K_-}\log K_--\sigma K_-\big)
\ee
as an upper bound for the derivatives added at the exit since $R(t_{\rm e})\leq R(t_{\rm e}^-)$. The strict gap gives the conclusion.

The same computation applies inside a passage under the same growth gap. Indeed, we can replace $t_{\rm e}^-$ by $t$ and $K_-$ by $K(t)$ throughout this step. Taking $N\geq K(t)+3+m_{\rm Sob}+1$ to allow for Sobolev embedding and the derivative in the torsion, we obtain the following estimate for each component $f$ of $U$ at sufficiently late times
\be
 \sum_{j=K(t)+1}^{K(t)+3}[f]_{j,R(t)}\leq C e^{-c'K(t)}
\ee
\ese
after decreasing $c'$ if necessary. This estimate concerns the original variables before multiplication by the source weights.
\end{proof}

\subsection{Nonlinear energy and velocity derivatives}

\label{subsec:five-recovery}

\paragraph{Growth of the energy of the nonlinear solution.}
At a smaller radius than in~\autoref{prop:direct-exit}, the bootstrap pointwise bounds control the lower derivatives of the transported frame in the nonlinear energy~\eqref{eq:rolling-Gevrey-energy-correct}.

We first specify a computable growth coefficient. In Euclidean coordinates $(P,G/\sqrt2,H)$ let $\mathcal Q$ be the quadratic map $(Q^P,Q^G/\sqrt2,Q^H)$ above. Write $\mathcal F$ for the right-hand sides of the equations for $W=(O,M,M^{-1},u,v)$ above~\eqref{eq:direct-array}, treating $P,\beta$ as parameters. Form the block diagonal matrix
\bse
\be
 \mathcal J=\operatorname{diag}\big(D\mathcal Q,\ P-(\Tr P)\operatorname{Id},\ D_W\mathcal F\big).
\ee
We differentiate the first block in the coordinates $(P,G/\sqrt2,H)$ with all indices included. In each entry of $\mathcal J$ we replace the polynomial coefficients by their absolute values and evaluate at the following componentwise upper bounds, setting $\beta=1$ and using the bootstrap frame bound for $\Xi_{\ve}$:
\be
 |P_{ij}|\leq n,\quad |G_{ijk}|\leq 3n^{3/2},\quad |H_j|\leq3n^{5/2},\quad
 |O_{ij}|,|u_{ij}|,|v_{ij}|\leq1,\quad |M_{ij}|,|(M^{-1})_{ij}|\leq 1+\Xi_{\ve}.
\ee
For the resulting nonnegative matrix $J^+$ we set
\bel{eq:five-row}
 C_{\rm tr}\coloneqq\max_i\frac12\sum_j(J^+_{ij}+J^+_{ji}).
\ee
\ese
Thus the calculation uses only $n$ and the prescribed frame bound. In particular it involves neither the order of truncation nor the number of walls encountered.

We let $L_*$ bound $h(t)/(\deltab t_{2q})$ throughout each passage starting at $t_{2q}$, including the first at $t_0$ and the left limit at each exit with the old cutoff. For $1<\gamma<\log4$ a sufficient choice for the estimate below is
\bel{eq:five-choice}
 \Cen>\max\Big(C_{\rm lin},\,2,\,\frac{C_{\rm tr} L_*}{\gamma}\Big).
\ee
For $\fsub(y)\gtrsim\sqrt y$ the hypotheses of~\autoref{prop:finite-passage} give a uniform choice of $L_*$. Indeed, denoting the constant in~\eqref{eq:finite-passage} by $C_{\rm pass}$, we have
\bse
\be
 h(t)=\int_{t_*}^t\beta(u)\,du\leq C_{\rm pass}t_{2q},\qquad
 L_*=C_{\rm pass}/\deltab .
\ee
We fix the order-two bounds independently of $\Cen$ before applying~\eqref{eq:five-choice}. This estimate holds at an exit with the preceding start time $t_{2q}$, and hence with the smaller of the two cutoffs. For other ridge rates we keep the uniform bound on $L_*$ as a condition whenever it is not supplied by this argument. The cutoff~\eqref{eq:maximum-pointwise-order} is unchanged. If we also use~\autoref{prop:direct-exit}, we can ensure its strict growth gap by requiring $\sigma\Cen>(s-1)(C_{\rm tr}+2)L_*$, when the coefficient bounds used below hold. Its tests at the larger radius must still be verified. Under~\autoref{prop:finite-passage} and the rate bounds of~\autoref{subsec:rolling-rates}, we also have $\sqrt{2+t}\lesssim t_{2q}\lesssim K$ and
\be
 \log^+(1/r)\lesssim 1+\sqrt{2+t}/\log t=o(K).
\ee
\ese
Indeed, we integrate the prescribed speed in~\eqref{mathringR-3-value} over $[t,t+1]$ using $\hsub\log t\lesssim\sqrt t$. Only the prescribed rate is evaluated beyond $t$.

If only the bound on $L_*$ is known, the same volume estimate follows from $\sqrt{2+t}\lesssim\rho(t)\leq\vatot(t)\leq a_*(t_*)+L_*\deltab t_{2q}$ by~\autoref{prop:ann-radial}, since $\sqrt{2+t}\lesssim K$ for fixed $t_*$ under the same upper bound on $\hsub$.

\begin{proposition}[Estimate of the five contributions to the energy of the nonlinear solution]\label{prop:five-energy}
On a fixed time interval assume the geometric and order-two hypotheses of~\autoref{prop:independent-growth}, nonnegative wall heights, the bootstrap pointwise bounds~\eqref{std-rolling-high}--\eqref{std-rolling-zero} (allowing~\eqref{eq:three-zero-target} for $n=3$, or the common amplitude for all shear and torsion components in~\autoref{prop:continuation-observed-speeds} below, with both frame bounds retained and the reduced weighted derivative estimates verified as in~\autoref{subsec:three-quadratic}) through $K=\Kmax(t)$ with polynomial amplitudes and polynomially bounded $R_\infty^{-1}$, and the hypotheses of~\autoref{prop:finite-passage} with $\hsub\log t\lesssim\sqrt t$. More generally, in place of the passage and upper rate hypotheses one may assume the stated bound on $L_*$ and $\log t+\log^+(1/r)=o(K)$ uniformly on late passages. Fix $\gamma(s-1)<\sigma<(s-1)\log4$ and choose $\Cen$ by~\eqref{eq:five-choice}. Assume the Gevrey regularity of the data and reference geometry and the hypotheses of~\autoref{thm:rolling-existence-conditional} on the observer, the positive limiting radius of the balls and their uniformly spacelike lateral boundary.

Fix the bootstrap pointwise constants and $R_\infty$ first. For $d$ and then $D_0$ sufficiently large, one can choose $t_*$ independently of $c$. For every such late $t_*$ there exists $c_*>0$ such that, with $2R_2(t)=z(t)=c(2+t)^{-D_0}$ and $0<c\leq c_*$, one has
\bse
\be
 \sup_{N'\geq0}\|Z(t_*)\|_{G^2_{s,2e^\sigma R_2(t_*)|N'}}
 \leq C(2+t_*)^{m_0}.
\ee
Here $Z$ is given by~\eqref{eq:direct-array} with $O(t_*)=\operatorname{Id}$. For every $N$ and every $t\geq t_*$ in the bootstrap interval one has
\bel{eq:five-energy}
 \mathcal E_{s,R_2|N}(t;U)^{1/2}
 \leq C(2+t)^m e^{2h(t)}
 \leq C' e^{\Cen a_*(t)} .
\ee
\ese
The constants are independent of $N$, $c$ and the endpoint of the bootstrap interval. The constants in the initial estimate are also independent of $t_*$, whereas $c_*$ may depend on $t_*$.
\end{proposition}

\begin{proof}
\noindent{\bf 1.} \emph{The transported frame.}
We use the transported frame starting at $t_*$. The entries of $\Omega$ above the diagonal are $\tfrac12e^{\va^i-\va^j}\vS_i{}^j$. The equations $\del_t O=O\Omega$ and $\Omega^{\mathsf T}=-\Omega$ therefore give polynomial bounds for each fixed number of derivatives available from $t_*$. Indeed, for an ordered multi-index $I$ the term $(\ehat_I O)\Omega$ has zero pairing with $\ehat_I O$ pointwise. Every remaining term has fewer derivatives on $O$, and we integrate inductively after restricting all fields to $\Mcal_t$. In particular $\ehat O$ grows at most polynomially.

The bracket of two orthonormal Iwasawa fields, multiplied by $\hache$, has coefficients given by the weighted torsion and derivatives of the exponents along $p_i\ve_i$. By the proof of~\autoref{lem:energy-scale} each coefficient is bounded by $2\beta$ up to an error smaller than every inverse power of $2+t$. The same error estimate holds for $X_i\log\hache$ and $X_i O$ since $p_i\lesssim e^{-\hsub}$ and the frame matrix is bounded. Koszul's formula gives $3\beta$ per connection entry in that frame up to the same error. Rotation of the three indices costs at most $n^{3/2}$ by the Euclidean norm. Likewise $D_{ij}$ is bounded by $\beta$ up to the same error. This proves the bounds used in~\eqref{eq:five-row} for $P,G,H$ after multiplication by $\beta$, with a rapidly decreasing remainder.

In the scaled variables~\eqref{eq:direct-array}, the derivatives of the frame equations with respect to $P$ cost $\Obig((2+t)^{-1})$. The corresponding derivative in the equation for $(2+t)^d x$ costs $\Obig((2+t)^d e^{-\hsub})$. Differentiation of the powers of $2+t$ and all terms in the last equation cost $\Obig((2+t)^{-1})$. The other blocks are exactly $\mathcal J$, with the middle block repeated for each fixed-frame component. Thus the symmetric part of $\del_Z F$ in the energy inner product is bounded above by $(C_{\rm tr}\beta+C/(2+t))\operatorname{Id}$ by the bound by sums of absolute values at fixed first index. This accounts once for every term with all derivatives on a single factor.

\vskip.2cm
\noindent{\bf 2.} \emph{The choice of the initial radius.}
We take $m_{\rm Sob}=1+\lfloor n/2\rfloor$, $m_{\rm cut}=m_{\rm Sob}+2$ and $0<c\leq1$. A direct use of Sobolev embedding at $z$ would introduce $c^{-m_{\rm Sob}}$ into the choice of $t_*$. We therefore introduce $c$ only beyond order $m_{\rm cut}$ in the auxiliary energy. With the inner product of Step~1 we set
\bse
\be
 W_j=\frac{(e^\sigma(2+t)^{-D_0})^j}{(j!)^s}\,c^{(j-m_{\rm cut})_+},
 \qquad
 \widetilde E_{N'}^2=\sum_{j=0}^{N'}W_j^2
       \sum_{|I|=j}\|\ehat_I Z\|_{L^2(\Mcal_t)}^2 .
\ee
These weights dominate the usual weights at $e^\sigma z$ and satisfy $\dot W_j/W_j=-jD_0/(2+t)$. We will choose $t_*$ using only the bootstrap bounds and the exponents fixed in Steps~3 and~4.

Take $K(t_*)\geq m_{\rm cut}+2$. At $t_*$ the orders through $m_{\rm cut}$ cost at most $C(2+t_*)^{m_0}$ in norm. Indeed $O$ is then constant in space, the connection uses at most one more derivative, and~\eqref{std-rolling-high} controls each fixed order polynomially. The differentiated exponentials are their values times polynomials in derivatives of the exponents. The bounds $u_{ij},v_{ij}\leq1$ and the weighted bracket formula of Step~1 thus suffice, uniformly in $V_{ij}$.

On the portion of $[t_0,t_*]$ reached by the solution, the order-two and frame bounds give the finite-time bounds~\eqref{eq:finite-geometric-test} by the reconstruction following~\autoref{prop:two-restart}. Steps~3 and~4 of its proof, in particular~\eqref{eq:finite-radius}, use only these bounds, the initial data and the geometry on this fixed interval. They give a common radius $R_c>0$ independently of the truncation and the endpoint of the bootstrap interval. Decreasing $R_c$ once for the fixed derivatives and compositions in the Iwasawa frame, we obtain a bound $B_*$ for the full $G^2_{s,R_c}$ norms of the components entering the energy~\eqref{eq:rolling-Gevrey-energy-correct} on this interval and of $Z(t_*)$ if $t_*$ is reached. Here $V_{ij}^{-1}\leq1$ is spatially constant. Neither $R_c$ nor $B_*$ depends on $c$.

Set $A_*=e^\sigma(2+t_*)^{-D_0}$. For $cA_*\leq R_c$ and $j>m_{\rm cut}$ we have
\be
 \frac{W_j(t_*)}{R_c^j/(j!)^s}
 =\Big(\frac{A_*}{R_c}\Big)^{m_{\rm cut}}\Big(\frac{c A_*}{R_c}\Big)^{j-m_{\rm cut}}
 \leq c\Big(\frac{A_*}{R_c}\Big)^{m_{\rm cut}+1}.
\ee
\ese
We now take $c_*$ small enough that $c_*A_*\leq R_c$ and $c_*B_*(A_*/R_c)^{m_{\rm cut}+1}\leq1$. The contribution of all orders $j>m_{\rm cut}$ to the norm is then at most one. Thus $\widetilde E_{N'}(t_*)\leq C(2+t_*)^{m_0}$ for every $N'$, without any prescribed rate of decay for $R_c$ as $t_*$ increases.

\vskip.2cm
\noindent{\bf 3.} \emph{Uniform estimates at the intermediate radius.}
On any finite bootstrap interval reaching $t_*$ we take $N'\geq\max(N+1,\sup K)+m_{\rm Sob}+1$. We argue up to first contact with $\widetilde E_{N'}=e^{\mu K}$, where
\bse
\be
 C_{\rm tr}L_*(s-1)/\Cen<\mu<\gamma(s-1)<\sigma .
\ee
We use the old $K$ on the left of an exit. For each entry $f$ of $Z$ and $\nu=0,1,2$ let $\ehat^\nu f$ collect the derivatives $\ehat_I f$ with $|I|=\nu$. For $K-2\leq j+\nu\leq N'-m_{\rm Sob}$, the proof of~\autoref{lem:missing-orders} gives
\be
 [\ehat^\nu f]_{j,z}
 \leq C c^{m_{\rm cut}-m_{\rm Sob}-\nu} r^{-n/2}(1+r)^{m_{\rm Sob}}
       (2+t)^{D_0(m_{\rm Sob}+\nu)}(1+j+m_{\rm Sob}+\nu)^{s(m_{\rm Sob}+\nu)}
       e^{-\sigma j}\widetilde E_{N'} .
\ee
Indeed each integral order $j+\nu+i$ with $0\leq i\leq m_{\rm Sob}$ exceeds $m_{\rm cut}$ for a late start. Passing from $W_{j+\nu+i}$ to the usual weight at $e^\sigma z$ gains $c^{m_{\rm cut}}$, while the shift costs at most $c^{-\nu-i}$. Since $\log t+\log^+(1/r)=o(K)$, the sum over these $j$ is $\Obig(e^{-\delta K})$ for some $\delta>0$ independent of $c$. At each strict increase of $K$, the left trace therefore supplies the additional spatial derivatives of $\ehat^\nu O$ through total order $K-1$ at a cost $C(2+t) e^{-\delta K_-}$, where $K_-$ is the old cutoff. These costs are summable since the old cutoffs are distinct integers.

Between successive changes of cutoff we estimate $\sum_{j=0}^{K-1-\nu}[\ehat^\nu O]_{j,z}$ successively for $\nu=0,1,2$. By~\eqref{std-rolling-high} and~\eqref{eq:relative-gevrey-exponential-summed}, the terms of orders $1$ through $K-1$ in the Gevrey norm of $\Omega$ sum to $\Obig((2+t)^{-2})$ for $D_0$ large, by the gain $z/R_\infty$. The sums for $\ehat^\nu\Omega$ through $K-1-\nu$ are polynomially bounded with exponents independent of $c,D_0$. Indeed we differentiate the exponential first and estimate the shifted derivatives of $\va,\vS$ using $z\leq R_\infty/2$ and the polynomial bound on $R_\infty^{-1}$. In $\del_t(\ehat^\nu O)$ the term $(\ehat^\nu O)\Omega$ cancels as in Step~1 when all outer derivatives fall on $O$. Every term with a prescribed inner derivative on $\Omega$ involves a lower value of $\nu$ on $O$. We take the Frobenius norm before the spatial supremum, so we preserve the cancellation without introducing a factor at each change of cutoff. The product estimate, the decrease of $z$ and Gronwall's inequality on each final ball, including the summable additions at the changes of cutoff, give a bounded sum for $\nu=0$ and polynomial sums for $\nu=1,2$.

We recover $P=ODO^{\mathsf T}$ and rotate $p_i\ve_i$ to obtain $X$. The weighted torsion and one derivative of $O,\va,M$ suffice for $G,H$. This gives the sums for $Z$ through $K-2$ and for $\ehat Z$ through $K-3$. The integral estimate above for $j+\nu=K-1$ supplies the last block of each sum, with exponentially small cost. The resulting sums at $z$ are bounded by $C(2+t)^p$ with a fixed exponent $p$ independent of $c,d,D_0$. Indeed the terms involving $(2+t)^d x$ decay faster than every power for each fixed $d$ by the factor $e^{-\hsub}$. Splitting off the last index gives
\be
 \sum_{j=1}^{K-1}[Z]_{j,z}
 \leq z\sum_{j=0}^{K-2}[\ehat Z]_{j,z}.
\ee
\ese
We first choose $d>p+3$, which fixes $p_0$, and then take $D_0>p+p_0+3$ sufficiently large for the preceding radius comparisons. The exponent $p$ here uses only the low-order polynomial bounds and the shifted sums above. The powers of $2+t$ depending on $D_0$ in the Sobolev estimate were absorbed by $e^{-(\sigma-\mu)K}$. This proves~\eqref{eq:direct-low} at $z$ even with every $\chi_k$ replaced by one.

\vskip.2cm
\noindent{\bf 4.} \emph{Summation at the highest orders.}
For a splitting $j=k_1+\cdots+k_l$ the inequality $\sum_i(k_i-m_{\rm cut})_+\leq(j-m_{\rm cut})_+$ preserves the usual product bound with the weights $W_j$. More precisely, if the largest block $k_1$ is at least $m_{\rm cut}$, we have the exact identity
\bse
\be
 \binom{j}{k_1,\ldots,k_l}W_j
 =\binom{j}{k_1,\ldots,k_l}^{1-s}
 W_{k_1}\prod_{i=2}^l\frac{(e^\sigma z)^{k_i}}{(k_i!)^s}.
\ee
Thus we put the largest block in the weighted integral square sum. For every other block of size $k$, the multinomial supplies a factor $\binom{2k}{k}^{1-s}$ by adding the blocks successively to the largest. Since $e^{\sigma k}\binom{2k}{k}^{1-s}$ is bounded, Step~3 controls the lower blocks at $z$. If $k\geq K-2$, we instead apply Sobolev embedding at $e^\sigma z$. As $k\leq N'/2$, the shift by $m_{\rm Sob}$ and one further derivative are available. The same calculation as in Step~3, now without $e^{-\sigma k}$, and the binomial gain in~\eqref{eq:energy-high-pair} bound the sum of these blocks by
\be
 C c^{m_{\rm cut}-m_{\rm Sob}-1}(2+t)^{m_1} r^{-n/2}(1+r)^{m_{\rm Sob}}
       e^{\mu K-\gamma(s-1)(K-2)} .
\ee
This is exponentially small uniformly in $c$. The outputs $j<m_{\rm cut}\max(2,\deg F)$ involve only a fixed number of derivatives and cost at most a polynomial by Step~1 and the pointwise bounds, taking $t_*$ so late that these orders and the reconstruction shifts are available.

For the other outputs, a single differentiated factor in $F$ gives exactly $\del_Z F\,\ehat_I Z$. With at least two differentiated factors we gain $(2+t)^{-p_0-3}$ from Step~3 or the exponential gain above. Young's inequality for the sums over orders therefore bounds their contribution to the norm inequality by $C(2+t)^{-3}\widetilde E_{N'}$.

For the spatial commutators we use Step~2 of the proof of~\autoref{prop:direct-exit}. With $q$ derivatives on $\ehat x+x\widehat c$ and $l=j-q\geq1$ on $Z$, the case $q\leq l$ leaves $l/(q+1)\leq\sqrt{jl}$. The coefficient sum is $\Obig((2+t)^{-3})$ and $-\dot W_j/W_j=jD_0/(2+t)$ absorbs this term. For $q>l$ we use the splitting $(q+1,l-1)$ for $\ehat x$, keeping $x$ in the integral norm at cost $(2+t)^{-d}\widetilde E_{N'}$. The other factor is $\ehat Z$ with the bound $(2+t)^{d-3}$ or the exponential gain above. For $x\widehat c$ we keep $(q,l)$ and use $l/(q+1)\leq1$. The second block of $Z$ has positive order $l$ and gives the same small factor as in the products above. The integral norm of $x\widehat c$ with weights $W_j$ is at most $C(2+t)^{-d}\widetilde E_{N'}$ by the product bound, since $e^\sigma(2+t)^{-D_0}$ lies below half the fixed radius of $\widehat c$. The divergence term costs $\Obig((2+t)^{-3})$ and the lateral flux has favorable sign.

Consequently, for fixed exponents $m_2,m_3$ we obtain
\be
 \del_t\widetilde E_{N'}\leq(C_{\rm tr}\beta+C/(2+t))\widetilde E_{N'}+C(2+t)^{m_2},
 \qquad
 \widetilde E_{N'}(t)\leq C(2+t)^{m_3}e^{C_{\rm tr}h(t)} .
\ee
\ese
We integrate from $t_*$ using Step~2 and the monotonicity of $h$. At the changes of cutoff the norm cannot increase. Since $h(t)\leq L_*\deltab t_{2q}$ and $(s-1)K\geq\Cen\deltab t_{2q}$ by~\eqref{eq:maximum-pointwise-order}, the strict gap in the choice of $\mu$ and $\log t=o(K)$ exclude first contact, including on an interrupted passage. All thresholds in Steps~3 and~4 are independent of $c$. We may therefore fix $t_*$ before choosing $c_*$ in Step~2.

\vskip.2cm
\noindent{\bf 5.} \emph{Recovery of the five weights.}
Step~3 now gives polynomial pointwise sums for $Z$ through $N+1$ and $\ehat Z$ through $N$ at $z$, uniformly in $c$. Write $\widetilde X_i=p_i\ve_i=\sum_l y_i^l\ehat_l$, obtained by rotating $X$. Set $w_{jk}=e^{\va^j-\va^k}$ in this calculation. The five entries of~\eqref{eq:rolling-Gevrey-energy-correct} are given in order by
\be
\begin{gathered}
 D_{ii},\qquad 2D_{ij}\ (i<j),\qquad
 (M^{-1})^k_l\Big(w_{jk}\big(\widetilde X_i M^l_j+
 y_i^p M^q_j\widehat c^l{}_{pq}\big)-w_{ik}\widetilde X_j M^l_i\Big),\\
 \widetilde X_i\va^j,\qquad w_{jk}\widetilde X_i M^k_j .
\end{gathered}
\ee
The third formula follows by expanding the bracket in the fixed frame. For $j<k$ we have $w_{jk}=u_{jk}$, for $j=k$ it equals one, and for $j>k$ it equals $V_{kj}e^{2h}v_{kj}$. Each summand thus costs at most one factor $e^{2h}$, with the fixed $V_{kj}$ included in the prefactor. The product inequality and the bounded volume give the first estimate in~\eqref{eq:five-energy}. The second follows from $h(t)\leq a_*(t)+C$ as in~\autoref{cor:linear-energy-uniform} and $a_*\gtrsim(2+t)^\eta$. The exponent $2$ in~\eqref{eq:five-choice} comes from this single conversion on the spatial ball $\Mcal_t$.
\end{proof}

\paragraph{The orders needed in the velocity equation.}
In the two error sums of~\eqref{eq:admitted-input}, differentiating a discarded term of order two requires up to three spatial derivatives in addition to those in the Gevrey sum. We first take $z=2R_2$ as in~\autoref{prop:five-energy}, then consider the pointwise radius.

\begin{proposition}[Spatial derivatives of the velocity at free times]\label{prop:velocity-input}
Assume the hypotheses of~\autoref{prop:five-energy} and~\autoref{prop:finite-passage}, the wall separation of~\autoref{lem:rolling-wall-separation} and the squeezing hypotheses of~\autoref{prop:admitted-velocity}. For~\eqref{eq:admitted-input} take only $t_0$, the entrances and exits reached by time $t$ and $t$ itself if free, without repetition. For $z=c(2+t)^{-D_0}$ as there, with $D_0$ sufficiently large and $c$ sufficiently small, one has
\bel{eq:velocity-full-tail}
 \sum_{j+\nu\geq K(t)}[\ehat^\nu U(t)]_{j,z(t)}
 \leq C e^{-\delta K(t)},\qquad 0\leq\nu\leq3,
\ee
for some $\delta>0$ at late times, including the left trace with the old cutoff. At every observation time $t$, with $\mathcal A_{\rm cut}(\ehat\vb)$ evaluated at radius $z(t)$ on $\Mcal_t$, one has
\bel{eq:velocity-free-input}
 \mathcal A_{\rm cut}(\ehat\vb)\leq C,\qquad
 \max_{j,l}\frac{\|\ehat_l(\vb)(v_j)\|_{G^\infty_{s,z(t)}(\Mcal_t)}}{1+q_j}\leq C .
\ee
The constants are independent of $c$, the truncation and the number of completed passages.
\end{proposition}
\phantomsection\label{rates:use:13862}

For the version at $z=R_\infty=cA(t)$ we require the gap $\sigma\Cen>(s-1)(C_{\rm tr}+2)L_*$ already discussed after~\eqref{eq:five-choice}. We fix $A\leq(2+t)^{-D_0}$ independently of $c$, nonincreasing with $-\dot A/A\geq D_0/(2+t)$ between consecutive comparison times and with polynomially bounded inverse. For each component $f$ of $U$, write $K_f=K-1$ for $\vS,\vT,\vb$ and $K_f=K$ for $\va,P,P^{-1}$. With $m_{\rm Sob}=1+\lfloor n/2\rfloor$ the same conclusions then follow under the additional bootstrap bounds
\bel{eq:velocity-shifts}
 \begin{aligned}
 \sum_{j+\nu\leq K_f}[\ehat^\nu f]_{j,z}
 &\leq C(2+t)^p\quad(\nu=0,1),\\
 \max_{\nu=2,3}\sum_{j+\nu\leq K_f}[\ehat^\nu f]_{j,z}
 +\max_{|I|\leq\min(K_f,m_{\rm Sob}+5)}\|\ehat_I f\|_\infty
 &\leq C(2+t)^{p'} .
 \end{aligned}
\ee
Here the constants are independent of $c$ and the endpoint, $p$ is fixed before $D_0$, and $p'$ may depend on $D_0$. These tests involve only orders already admitted. At $z=2R_2$ they follow from~\eqref{std-rolling-high}--\eqref{std-rolling-zero}: passing from $R_\infty$ to $z\leq R_\infty/2$ costs at most $C_s R_\infty^{-\nu}$ for the indicated shifts. At $z=R_\infty$ only the first derivative outside the sum requires an exponent fixed before the radius decay. In fact for $2+t\geq1/c$ the second line follows from the unshifted bound with a possibly larger $p'$, since each shift costs at most $K^s/(cA)\leq(2+t) K^s/A$. Uniformity in $c$ on the earlier interval is part of the test.

\paragraph{The first derivative during a bounce.}
For $3\leq n\leq9$ we may reduce the first line of~\eqref{eq:velocity-shifts} when $z=R_\infty$. Keep the unshifted bounds and the second line for every component. For $\nu=1$ keep $\va,\vb,P,P^{-1}$ throughout. Among the shear and torsion components keep only the active wall coefficient during each bounce, through the left limit at exit. At free times none is needed. This reduction concerns the auxiliary energy and the recovery of the velocity. A separate estimate for unweighted first derivatives at free times, when required, is given in~\autoref{cor:free-first-line} below.

\begin{proof}
\noindent{\bf 1.} \emph{The auxiliary energy.}
We estimate the auxiliary energy at $e^\sigma Lz$, where $L=1$ for $z=R_\infty$. For $z=2R_2$ we may take any fixed $L\geq1$ since $Lz\leq R_\infty/2$ after decreasing the upper bound on $c$. We choose $L$ so that
\bse
\be
 (\sigma+\log L)\Cen>(s-1)(C_{\rm tr}+2)L_* .
\ee
This choice leaves~\eqref{eq:five-choice} unchanged at the smaller radius. We apply Steps~1--4 of the proof of~\autoref{prop:five-energy} with $m_{\rm cut}=m_{\rm Sob}+4$ and $Lc$ in place of $c$, replacing $(2+t)^{-D_0}$ by $A$ if $z=R_\infty$. The logarithmic derivatives of the weights are at most $-jD_0/(2+t)$ and their jumps are nonpositive. On compact intervals the terms $j=0$, $\nu\leq2$ in~\eqref{eq:velocity-shifts} give the low-order bounds for~\eqref{eq:finite-geometric-test} independently of $c$. The second line supplies the $m_{\rm cut}+1$ derivatives needed to initialize $Z$. In Step~4, if every input block has size less than $m_{\rm cut}$, we use its fixed-order bound, including one derivative for the spatial commutator. Otherwise the identity for the largest block applies. Thus the fixed orders never cost a negative power of $c$.

In Step~3 the sum over orders $j\geq1$ at radius $Lz$ for the components retained for $\nu=1$ is at most $CLz(2+t)^p$ by splitting off the last index. The exponential series then bounds each exponential of a linear form in $\va$ by a constant times its supremum. Differentiating first and using~\eqref{eq:velocity-shifts} bounds the sums for $\ehat^\nu\Omega$, $\nu\leq2$, through total order $K-1$ by fixed polynomials. The homogeneous Gevrey seminorm of $\Omega$ is $\Obig((2+t)^{-2})$ for $D_0$ sufficiently large. This gives exactly the estimates on $O$ and the reconstructed components used there. In particular we may choose $d$ from $p$ before increasing $D_0$. Indeed the first derivatives of $P,O,M,u,v$ use only the first line of~\eqref{eq:velocity-shifts}. For the weighted shear and torsion we justify this assertion for the omitted components below. All second derivatives of $O,\va,M$ there are multiplied by some $p_i=e^{\va^i-\vatot}$, which absorbs every fixed polynomial, including the cost of two derivatives of $\Omega$ in the equation for $O$. For $K\geq2$ the second line gives the following bound for any omitted component $f$
\be
 \sum_{j+1\leq K-1}[\ehat f]_{j,z}
 \leq\|\ehat f\|_\infty+z\sum_{j+2\leq K-1}[\ehat\ehat f]_{j,z}
 \lesssim(1+z)(2+t)^{p'} .
\ee
Write $e^{-\psi}$ for the weight of an omitted component $f$. A shear weight is a sum of consecutive symmetry walls in the exponent $\psi$. For $\vT^k{}_{ij}$ with $i<j$, the difference between its form and $w_1$ is $(\epsilon_k-\epsilon_1)+(\epsilon_{n-1}-\epsilon_i)+(\epsilon_n-\epsilon_j)$, a sum of symmetry walls. It is empty only for $\vT^1{}_{(n-1)n}$. Consequently each omitted weight contains an inactive wall, also for $n=3$. The height bounds and spatial separation give $\psi\geq c_0\hsub$ on the ball, for some $c_0>0$. Since $\va$ is included in the first derivative estimate, the exponential series gives
\bel{eq:inactive-first-shift}
 \|\ehat(e^{-\psi}f)\|_{G^\infty_{s,z|K-2}}
 \lesssim e^{-c_0\hsub}\bigl((2+t)^{p'}+(2+t)^{2p}\bigr).
\ee
Thus the factor depending on $p'$ is absorbed for each fixed $D_0$. This also bounds the positive orders of the corresponding entry of $\Omega$ after multiplication by $z$. The active entry uses the first line directly. The last blocks of $Z$ are supplied by Step~3 of~\autoref{prop:five-energy}. We obtain
\be
 \widetilde E_{N'}(t)\leq C(2+t)^{m}e^{C_{\rm tr}h(t)}
\ee
\ese
for arbitrarily large $N'$, with the same starting time and the same choice of $c$.

\vskip.2cm
\noindent{\bf 2.} \emph{Recovery on the observation ball.}
We recover $\vb$ from the diagonal of $D$, $\vS_i{}^j$ from $2V_{ij}e^{2h}v_{ij}D_{ij}$ for $i<j$, and $\vT$ from the brackets of the columns of $M$ by applying $M^{-1}$. These formulas involve at most one spatial derivative. For $k\geq K-3$, they give
\bse
\be
 W_{k+1}\Big(\sum_{|I|=k}\|\ehat_I U\|_2^2\Big)^{1/2}
 \leq C(2+t)^{m_1} e^{2h}\big(1+\widetilde E_{N'}\big),\qquad k+1\leq N'.
\ee
Indeed we count the derivative in the bracket among the $k+1$ derivatives and sum over all its possible positions. For terms without this derivative we use $W_{k+1}\leq W_k$ at late times. We put the largest block in the integral norm. Each other block has the binomial gain of Step~4 of~\autoref{prop:five-energy}, so the lower orders cost a polynomial and the higher orders are exponentially small. The fixed structure coefficients have a bounded weighted norm. Only the shear conversion costs $e^{2h}$, with $V_{ij}$ bounded for the fixed $t_*$.

For $j+\nu\geq K$, Sobolev embedding on the whole ball now gives
\be
 [\ehat^\nu U]_{j,z}
 \leq C c^{m_{\rm cut}-m_{\rm Sob}-\nu-1}r^{-n/2}(2+t)^{m_2}
 (1+j)^{s(m_{\rm Sob}+\nu+1)} L^{-j}
 e^{(C_{\rm tr}+2)h-\sigma j}.
\ee
\ese
Here $N'\geq j+\nu+m_{\rm Sob}+1$ suffices. The power of $c$ is nonnegative even for $\nu=3$. We sum from $j=K-\nu$, using $\log t+\log^+(1/r)=o(K)$ and $(s-1)K\geq\Cen\deltab t_{2q}$ with $h\leq L_*\deltab t_{2q}$. The choice of $L$ gives~\eqref{eq:velocity-full-tail}. The estimate holds before any increase of $K$, since the calculation uses the old bounds throughout the passage.

\vskip.2cm
\noindent{\bf 3.} \emph{The reflection defect and the constraint.}
Combining~\eqref{eq:velocity-shifts} and~\eqref{eq:velocity-full-tail} bounds the full Gevrey sums of $\ehat^\nu U$, $0\leq\nu\leq3$, by fixed polynomials. For $D_0>p+2$ we evaluate all norms at the Gevrey radius $R=z(t)$ throughout the evolution from $t_0$ to $t$. At an earlier time $v$ the sum of the weighted norms of the spatial derivatives of $\va$ of order at least one is bounded by $CR(2+v)^p$ by the first derivative estimate. Thus the product estimate for exponentials preserves the decay of the discarded brackets. By the decompositions in~\autoref{lem:linearized-wall-remainder} and the bounds for the slowly varying components in Lemmas~\ref{prop:linear-gravity-protected} and~\ref{prop:linear-symmetry-protected}, on a late bounce the sums for
\bse
\be
 P_A\del_t\vb,\qquad w_A\cdot\del_t\vb-4C_A^2W_A,
 \qquad \del_t C_A
\ee
and their first spatial derivatives are $\Obig_m((2+v)^{-m})$ for every fixed $m$. Indeed we use the algebraic decompositions before truncating. Each discarded term $e^\varphi\pi$ carries an inactive or subdominant bracket and at most two spatial derivatives. By the product rule and~\eqref{eq:relative-gevrey-exponential-summed}, for $\nu=0,1$ we have
\be
 \|\ehat^\nu(e^\varphi\pi)(v)\|_{G^\infty_{s,R}}
 \leq C(2+v)^{m_3}\exp\big(\sup_{\Mcal_v}\varphi+CR(2+v)^p\big).
\ee
Here $\sup\varphi\leq-c_1\hsub(v)$ for some $c_1>0$, and $\hsub(v)\gtrsim(2+v)^\eta$. The same estimate holds for $\del_t\vb$ on a Kasner segment and for $G(\vb,\vb)$ at a free time, together with their first derivatives. For the latter we expand the Hamiltonian constraint before estimating: every potential is small at the selected time and each remaining term carries a subdominant bracket, as in the proof of~\eqref{eq:relative-wall-remainders}.

On a complete bounce starting after $t_{2q}$ we have $t_e-t_{2q}\lesssim t_{2q}^2$. The preceding bounds and the entrance height imply the smallness conditions for the normal dynamics~\eqref{eq:normal-passage-test} for late $t_{2q}$. In the reflected case we have $w_A\cdot(\vb(t_e)-\vb(t_i))\gtrsim t_{2q}^{-2}$ throughout the exit ball by~\autoref{prop:linear-depth}. Its homogeneous Gevrey seminorm is at most $CR(2+t_e)^p=o(t_{2q}^{-2})$ for $D_0$ large. Expanding the inverse of this difference about its order-zero value at each point by the chain rule, we obtain a norm bounded by $Ct_{2q}^2$ and a polynomial bound for its first derivative. The normal energy identity of~\autoref{prop:linear-normal-reflection}, written with $\del_t(C_A^2)=2C_A\del_t C_A$, now gives
\be
 \|\ehat_l(\vb(t_e)-R_A\vb(t_i))\|_{G^\infty_{s,R}}
 \leq C_m t_{2q}^{-m}
\ee
\ese
for every fixed $m$. Both endpoint potentials have the same rapid decay. For positive entrance speed the height stays above its entrance value and we integrate the entire force, with the identity in place of $R_A$. An unfinished bounce requires no reflection estimate.

\vskip.2cm
\noindent{\bf 4.} \emph{Summation at free times.}
We include the passages starting before the late-time threshold in a single compact interval by~\eqref{eq:finite-passage}. The initial term of~\eqref{eq:admitted-input} and the contributions on this compact interval are uniformly bounded by~\eqref{eq:finite-radius}, decreasing the upper bound on $c$ once if necessary. At each late increase the sum of incoming orders for $\ehat_l\vb$ is bounded directly by~\eqref{eq:velocity-full-tail} with $\nu=1$ and the old cutoff. The old cutoffs at strict increases are distinct, and $1+q_j$ grows polynomially in $K_-$ by~\eqref{eq:finite-passage}. The second term is therefore summable. Step~3 bounds the last two sums since $2G(\vb,\ehat_l\vb)=\ehat_l G(\vb,\vb)$, the multipliers $(1+q_j)(1+\|d_j^{-1}\|_\infty)$ grow at most polynomially, and the entrance times and the exit times separately have uniform spacing by~\autoref{prop:linear-depth} and the bounded velocity. The errors on the disjoint Kasner segments are bounded by the integral of a rapidly decreasing function. This proves $\mathcal A_{\rm cut}(\ehat\vb)\leq C$.
In fact, for the spatial input in~\eqref{eq:rolling-gevrey-velocity} the same proof gives
\be
 \sup_{K\geq0}\max_l\mathcal A(\ehat_l(\vb))\leq C
 \qquad\text{on }\Mcal_t\text{ at }R=z(t).
\ee
Indeed Step~3 bounds the full norms of the defects and of the scalar in~\eqref{eq:velocity-input-sum}. On the initial interval we use~\eqref{eq:finite-radius} at the same radius. Fix the time $t$ and use $R=z(t)$ on the whole preceding interval. Every finite truncation of $\mathcal A$ has the same summable majorant. At $z=R_\infty$ we use both lines of~\eqref{eq:velocity-shifts} for the orders already available and~\eqref{eq:velocity-full-tail} for the remaining orders. By~\eqref{eq:rolling-derivative-factor}, $R\Lambda\lesssim1$ for $D_0$ large. We apply~\autoref{thm:rolling-gevrey-velocity} with a single truncation order throughout the history. Since $\sum_{\nu\geq0}C^\nu/(\nu!)^{s-1}<\infty$, monotone convergence gives the second bound in~\eqref{eq:velocity-free-input}. When only the orders available at each entrance are controlled, we use~\autoref{prop:admitted-velocity} instead.
\end{proof}

\paragraph{Recovery with the smaller cutoff.}
The following comparison permits the use of~\eqref{eq:smaller-frozen-order} in the energy and velocity estimates. It also identifies the input about the wall coefficients needed before estimating the velocity.

\begin{corollary}[Energy growth and recovery of the new orders with logarithmic ridge thickness]\label{cor:smaller-cutoff-energy}
Under the geometric and regularity hypotheses of~\autoref{prop:five-energy} and~\autoref{prop:velocity-input}, take the logarithmic thickness~\eqref{eq:single-ridge-law} and the switching levels~\eqref{eq:common-switching}. Use their provisional estimates through the corresponding orders with $K=K_q^{(s)}$ from~\eqref{eq:smaller-frozen-order}. Then~\eqref{eq:velocity-full-tail} and~\eqref{eq:velocity-free-input} hold for this choice as well. At a change of cutoff the recovery uses $K_-$, irrespective of the size of $K_+-K_-$. The comparison of exponential rates is uniform for the scaled data of~\autoref{sec:three-bootstrap} on the provisional intervals there.
\end{corollary}
For the scaled data we include the initial conversion cost $O(L)$. If the growth exponents coincide, we must compare the constants in~\eqref{eq:shifted-cutoff-cost} and the tail estimate separately.
\phantomsection\label{rates:use:13967}

\begin{proof}
\noindent{\bf 1.} \emph{The cost on a passage.}
With $D_q=t_{2q}$, \eqref{eq:passage-size-ridge} gives $a_*+h\lesssim\sqrt{D_q}\,(\log D_q)^{3\beta/2}$. The lower radial bound and $\rho\leq\vatot$ give $2+t\lesssim D_q(\log D_q)^{3\beta}$. In particular $\sqrt{2+t}=o(K)$, and~\eqref{eq:prescribed-spatial-radius} gives $\log^+(1/r)=O(1+\hsub(t+1))=o(K)$. For the scaled data $L\lesssim\sqrt{D_q}=o(K)$. Thus for any fixed $C_K>0$ the comparisons hold from a sufficiently late start. On a bounded range one can increase $C_K$ to meet the same strict inequalities, since $D_q$ is bounded away from zero.

\vskip.2cm
\noindent{\bf 2.} \emph{The integral and pointwise bounds.}
In Steps~{\bf 3} and~{\bf 4} of~\autoref{prop:five-energy} take $0<\mu<\gamma_{\rm en}(s-1)<\sigma$, where $\gamma_{\rm en}$ denotes the factorial gain exponent in~\eqref{eq:shifted-cutoff-cost}. The first contact argument uses $C_{\rm tr}h+O(\log t)<\mu K$ at late starts. The gain for each additional high factor follows from~\eqref{eq:shifted-cutoff-cost} with $\mu K$ in place of $\Cen a_*$. In the Sobolev estimate of~\autoref{prop:velocity-input}, the logarithm of the tail bound for a fixed shift is at most
\be
 (C_{\rm tr}+2)h-\sigma K+
 O\bigl(\log t+\log^+(1/r)+\log K\bigr)
 \leq -(\sigma-o(1))K .
\ee
The same comparison absorbs the initial $O(L)$ in the scaled case. The bound~\eqref{eq:exit-tail} uses the gain $\sigma(1-\theta)K_-$ for the weighted norm there. At a strict increase the old integer values are distinct, and the number of preceding passages is polynomial in $K_-$ by Step~{\bf 1} and the count estimate. The summation of Step~{\bf 4} of~\autoref{prop:velocity-input} therefore applies without change.

\vskip.2cm
\noindent{\bf 3.} \emph{Dependence on the incoming coefficient.}
For velocity at the pointwise radius we still use~\eqref{eq:velocity-shifts} in its reduced form. At a free entrance the weighted tail is available before estimating the derivative of the newly active coefficient. {The proof above uses the first derivative of the active coefficient through $K-2$ during a bounce. For the energy and velocity alone we reduce this requirement in~\autoref{cor:active-finite-orders} below.} Its propagation from entry uses the discarded terms in its evolution. {Thus the energy supplies the new orders at an exit. At the next entrance the quantity still to estimate for $n=3$ is $\Lambda_{i,1}$ in~\eqref{eq:three-entry-log-first}, with the first derivative taken before truncation at $K_i-2$.}
\end{proof}

{
\paragraph{The active coefficient at an entrance.}
The cost of differentiating a wall integral in the shear and torsion equations differs from the cost of estimating the velocity. For the latter, the factorials already present in the auxiliary energy allow us to retain just a fixed number of low orders at each entrance.

\begin{corollary}[Velocity estimates from finitely many low orders of the incoming coefficient]\label{cor:active-finite-orders}
Assume the hypotheses of~\autoref{prop:velocity-input} except for the first derivative bound on shear and torsion, with the following replacement. Use the pointwise radius $z=cA$ of~\autoref{prop:velocity-input} in dimensions $3\leq n\leq9$, with $2+t\lesssim K^2$, $K$ polynomially bounded, and either cutoff under its respective hypotheses. Retain the unshifted and second-line bounds in~\eqref{eq:velocity-shifts} for all components and the first derivative bound for $\va,\vb,P,P^{-1}$. In place of the first derivative bound for $\vS,\vT$, it suffices for~\eqref{eq:velocity-full-tail} and~\eqref{eq:velocity-free-input} to have, at every late entrance $l_i$ reached,
\bel{eq:active-finite-orders}
 \sum_{k=1}^{m-1}\chi_k(l_i)[C_{A_i}(l_i)]_{k,z(l_i)}
 \lesssim (2+l_i)^{-M},
 \qquad J=\lfloor K^{1/4}\rfloor\quad\text{in~\eqref{eq:old-block-test}}.
\ee
Here $M>p_0+4$, $m>16(p+M)/(s-1)$ is a fixed integer and $D_0$ is sufficiently large after $M,p$. The same test applies to the last entrance if the observation precedes the exit.
\end{corollary}
\phantomsection\label{rates:use:14001}

\begin{proof}
\noindent{\bf 1.} \emph{Propagation up to the observation.}
Write $\widetilde t=2+t$. The exponent $p_0$ in the bound for $\del_Z^lF$, $l\geq2$, can be fixed independently of $d$. Indeed, the equation for $\widetilde t^d x$ contains the product of $P-(\Tr P)\operatorname{Id}$ with $\widetilde t^d x$ and the linear term $d\widetilde t^{d-1}x$. No other nonlinear term incurs a positive power from this scaling.

Fix $B>\max(0,p'+M+1)$. If $c<\widetilde t^{-B}$, the sum of all positive orders of the active coefficient through $K-1$ is $\Obig(z\widetilde t^{p'})$ by the second line of~\eqref{eq:velocity-shifts}, splitting off one derivative as above~\eqref{eq:inactive-first-shift}. This estimate holds at every earlier time with its own radius and cutoff. Otherwise $c^{-1}\leq\widetilde t^B$. On the observed part of the current bounce, each fixed derivative through $m+1$ then costs at most a polynomial in $\widetilde t$ by the unshifted bounds. These orders are available at a late entrance. Every term in $\del_t C_{A_i}$ contains a discarded factor, so its derivatives through $m-1$ are rapidly decreasing by the decomposition in Step~{\bf 3} of~\autoref{prop:velocity-input}. Here $\widetilde t\lesssim(2+l_i)^2$ by~\eqref{eq:finite-passage}, and we use only the equations through the observation. Since $z(t)/z(l_i)\leq((2+l_i)/\widetilde t)^{D_0}$, the low orders in~\eqref{eq:active-finite-orders} cost $\Obig(\widetilde t^{-M})$ throughout. For $m\leq k<K$ the unshifted estimate and the sum following~\eqref{eq:direct-low} give $o(\widetilde t^{-M})$.

\vskip.2cm
\noindent{\bf 2.} \emph{The transported frame.}
First use $\chi_k$ at every time. When $c<\widetilde t^{-B}$ at the observation, repeat the estimate with unit weights on the entire preceding interval. The positive orders of each weighted shear or torsion component sum to $\Obig(\widetilde t^{-M})$ with these weights. Indeed, the positive orders of $\va$ cost $\Obig(z\widetilde t^p)$, the undifferentiated component costs at most $C\widetilde t^p$, and the inactive weights give~\eqref{eq:inactive-first-shift}. Set $V=\sum_{1\leq k<K}\chi_k[O]_{k,z}$. On each fixed final ball, skew symmetry and the product inequality following~\eqref{eq:old-block-test} give, between changes of cutoff,
\be
 \del_t V+D_0 V/\widetilde t\leq C\widetilde t^{-M}(1+V).
\ee
In the first contact argument of~\autoref{prop:five-energy}, $V(t_*)=0$. At a strict increase the old weights do not increase and the added orders cost $C(2+t_e)e^{-\delta K_-}$ by Step~{\bf 3} there. After multiplication by $(2+t_e)^{D_0}$ these costs remain summable over distinct integers $K_-$. Integration gives $V\lesssim\widetilde t^{1-M}$.

The reconstruction of $P,G,H$ now gives the first test of~\eqref{eq:direct-low}. In fact the undifferentiated weighted entries are bounded by Step~{\bf 1} of~\autoref{prop:five-energy}, and the derivatives of $O,\va,M$ in the connection carry $p_i=e^{\va^i-\vatot}$. For $c^{-1}\leq\widetilde t^B$, shifting an order in a weighted sum costs at most $C K^s/z$, since $(j+1)^s\chi_j/\chi_{j+1}=e^{-\sigma}(j+1)(J+j+1)^{s-1}$ for $j<J$ and $\chi_j/\chi_{j+1}\leq e^{-\sigma}4^{s-1}$ otherwise. For smaller $c$ we differentiate $\del_t O=O\Omega$ once and twice, as in Step~{\bf 3} there, using the unweighted positive sum and the polynomial shifted bounds. Thus all required shifts cost fixed powers independent of $d$, apart from the rapidly decreasing $\widetilde t^d x$ terms. Taking $d$ sufficiently large gives the two remaining tests in~\eqref{eq:direct-low}.

\vskip.2cm
\noindent{\bf 3.} \emph{The integral estimate.}
For outputs $j\geq\sqrt K$ the largest block has size at least $J$ and $m_{\rm cut}$ for large $K$. Hence the weights $W_j$ in~\autoref{prop:five-energy} leave exactly the usual weights at $e^\sigma z$ on the other blocks before the binomial gain. Steps~{\bf 1} and~{\bf 2} of~\autoref{prop:direct-exit} apply with the tests just proved. For the two high factors we keep the gain of~\eqref{eq:energy-high-pair}. For $j<\sqrt K$ and $c^{-1}\leq\widetilde t^B$ the extra factor $c^{-m_{\rm cut}}$ costs only a polynomial, so the low outputs cost at most $\exp(C\sqrt K\log K)$. For smaller $c$ use Step~{\bf 4} of~\autoref{prop:five-energy} with unit weights in~\eqref{eq:direct-low}.

Only the terms with all derivatives on a single factor contribute to $C_{\rm tr}\beta$. Integrating the additive error with $K$ nondecreasing gives, for some fixed $m_1$,
\be
 \widetilde E_{N'}(t)\leq C\widetilde t^{m_1}
 \exp\big(C_{\rm tr}h(t)+C\sqrt K\log(2+K)\big).
\ee
The extra exponent is $o(K)$, preserving the strict gap at first contact. In recovering $U$ at orders $k\geq K-3$, a largest block again has size at least $J$ and the other blocks have the same binomial gain. Thus the tail estimate holds with a possibly smaller $\delta$. Steps~{\bf 3} and~{\bf 4} of~\autoref{prop:velocity-input} require small positive orders only for $\va,\vb$. The remaining shifts in discarded terms cost fixed powers by the second line of~\eqref{eq:velocity-shifts} and the tail just obtained.
\end{proof}
}

\addtocontents{toc}{\protect\enlargethispage{2\protect\baselineskip}}
\section{Pointwise estimates at successive wall encounters}
\label{sec:successive-wall-encounters}

\subsection{Velocity at free times and counting the bounces}
\label{subsec:propagation-upper}

\paragraph{Pointwise estimates for the velocity.}
We use the radial bounds of~\autoref{subsec:reference-radius} and the energy estimates of~\autoref{sec:linear-higher-order-estimates} to control the velocity at free times and count the bounces. During each bounce the spatial derivatives of the time integral of the active wall bracket enter the equations for the shear or torsion. For a complete reflection the leading term of this integral is a quotient. Its denominator is the incoming wall coefficient, which may itself contain derivatives from earlier reflections.

We isolate these contributions and control the high orders in~\autoref{prop:impulse-gradient} and~\autoref{lem:last-window} below, respectively. We then examine which derivatives can reach a later active coefficient when a wall is absent. For $4\leq n\leq9$, \autoref{prop:incoming-second} below reduces the estimate at free times to signed sums involving second derivatives of the incoming coefficients. \autoref{lem:algebraic-gain} and~\autoref{lem:projection-degree} below relate the gain $(n-3)\delta$ to the minimum number of intervening transfers.

We use these estimates in the criteria of~\autoref{sec:closure-common}. For $n=3$ each of the walls $1$ and $2$ can affect the coefficient of the other directly. We study this interaction in~Sections~\ref{sec:three-bootstrap} and~\ref{sec:three-returns}. Table~\ref{tab:successive-passages} summarizes the notation.

\begin{table}[htbp]

\centering
\caption{Notation for successive wall passages in Sections~\ref{sec:successive-wall-encounters}--\ref{sec:three-returns}.}
\label{tab:successive-passages}
\smallskip
\small
\renewcommand{\arraystretch}{1.13}
\begin{tabular}{@{}ll@{}}
\toprule
Notation & Meaning\\
\midrule
$[l_i,r_i],\ A_i$ & Passage and active wall, stopping at observation if necessary\\
$q_i=\qnum(l_i)$ & One plus the number of exits by $l_i$ (\autoref{def:billiard-decomposition})\\
$\widetilde t_i=2+l_i,\ \ell_i=\log l_i$ & Time scale and logarithmic weight at entry\\
$u_i=w_{A_i}\cdot\vb(l_i),\ C_i=C_{A_i}(l_i)$ & Incoming normal velocity and wall coefficient\\
$I_i(v)=\int_{l_i}^v 2C_{A_i}(w)W_{A_i}(w)\,dw$ & Integral of the active wall bracket up to $v$~\eqref{eq:accumulated-impulse}\\
$f_i=-u_i/C_i$ & Leading term of $I_i(r_i)$ for a complete reflection\\
$\mathcal D_{A_i,l_i}I_i(v)$ & Spatial derivative term in the shear or torsion~\eqref{eq:spatial-impulse-operator}\\
$H(t)$ & Supremum of norms of the differentiated signed sums~\eqref{eq:impulse-gradient-sum}\\
$Z_{i,d}$ & Weighted second derivatives of the incoming coefficient~\eqref{eq:signed-incoming}\\
$\lambda_i(v)$ & Fraction of the integral in the leading profile~\eqref{eq:observed-fraction}\\
\midrule
$K(t)=\Kmax(t)$~\eqref{eq:maximum-pointwise-order}, $K_f$ & $K_f=K-1$ for $\vS,\vT,\vb$ and $K_f=K$ for $\va,P,P^{-1}$~\eqref{eq:velocity-shifts}\\
$z(t)=R_\infty(t)=cA(t),\ R_2(t)$ & Pointwise and energy radii in~\eqref{eq:velocity-shifts} and~\eqref{R2-val}\\
$[f]_{j,R}$ & Contribution of order $j$ to the Gevrey norm~\eqref{eq:pointwise-order-block}\\
$\rho^2=-G(\va,\va),\ Y=-G(\va,\vb)$ & Squared radius and radial factor at $x_*$~\eqref{eq:ann-radial}\\
\bottomrule
\end{tabular}
\end{table}

\begin{lemma}[Spatial derivatives of the velocity at the pointwise Gevrey radius]\label{lem:delayed-free}
Assume the hypotheses of~\autoref{prop:velocity-input} at the original energy and pointwise radii. Take $z=R_\infty=cA$ as in~\eqref{eq:velocity-shifts}, with $0<c\leq1$ and $D_0>4$. In~\eqref{eq:pointwise-order-block}, $[f]_{j,R}$ is the nonnegative contribution of the spatial derivatives of order $j$ to the Gevrey norm. For $f=\ehat\vb$, $j$ counts the additional derivatives. {For every $0<\epsilon<1$ there is $\kappa>0$ such that at every sufficiently late free time $t$ with $2+t\geq1/c$, without either shifted estimate in~\eqref{eq:velocity-shifts}, one has}
\bel{eq:delayed-free}
 {\|\ehat\vb(t)\|_\infty\leq C_\epsilon\qnum(t)\,c^{-1}(2+t)^\epsilon,}\qquad
 \sum_{1\leq j\leq\lfloor(2+t)^\kappa\rfloor}[\ehat\vb(t)]_{j,z(t)}
 {\leq C_\epsilon(2+t)^{2+\epsilon-D_0}.}
\ee
{The constants and the threshold are independent of $c$, the truncation and the endpoint. If the fixed-order bounds of~\autoref{cor:free-velocity-derivatives} hold uniformly, the first bound improves to $C\qnum(t)$.}
\end{lemma}
\phantomsection\label{rates:use:14088}

{The term $j=0$ is the first derivative itself. It has the same size at every Gevrey radius. We apply the differentiated Hamiltonian constraint to this term. For $j\geq1$ the smaller radius at the observation time supplies a factor for each additional derivative.}

\begin{proof}
\noindent{\bf 1.} \emph{Choice of the earlier exit.}
Write $A(v)^{-1}\lesssim(2+v)^D$. {Choose $\delta>0$ with $2D\delta<\epsilon$ and $\delta<1/(1+D)$. Take $t$ large enough that $(2+t)^\delta\geq2+t_0$, and take the last $v=t_{2q}$ with $2+v\leq(2+t)^\delta$.} By the passage bound~\eqref{eq:finite-passage}, applied up to the intermediate time, we have
\be
 (2+t)^{\delta/2}\lesssim 2+v\leq(2+t)^\delta,\qquad K(v)\gtrsim(2+t)^{\delta/2}.
\ee
{Let $\eta>0$ satisfy $\hsub(w)\gtrsim (2+w)^\eta$. Fix $0<\kappa<\delta\min(1,\eta)/2$} and set $J=\lfloor(2+t)^\kappa\rfloor$. All orders through $J+3$ are available from $v$ onwards by~\eqref{eq:maximum-pointwise-order}. We restrict the fields at all earlier times to the spatial ball $\Mcal_t$ and evaluate their Gevrey norms at the radius $R=z(t)$. {We have $1/z(v)\lesssim c^{-1}(2+t)^{D\delta}$ and $R/z(v)\lesssim(2+t)^{D\delta-D_0}$. By~\eqref{std-rolling-high} and $1/c\leq2+t$ we obtain}
\be
 \sum_{j=1}^J[\ehat\vb(v)]_{j,R}
 \leq \frac{C}{z(v)}\sup_{j\geq1}(j+1)^s\big(R/z(v)\big)^j
 {\leq C_\epsilon(2+t)^{1+\epsilon-D_0}.}
\ee
{For $j=0$ we keep $\|\ehat\vb(v)\|_\infty\lesssim c^{-1}(2+t)^{D\delta}$ separate.}

\vskip.2cm
\noindent{\bf 2.} \emph{Errors after the earlier exit.}
For each multi-index of length $k\leq J+3$, the unshifted bounds at times $w\in[v,t]$ give a bound $C(2+t)^M(C(2+t)^{D+1})^k(k!)^s$ for the derivatives of $U$, with $M$ fixed. Differentiating a discarded term through order $J+1$ thus costs at most $\exp(C(J+3)\log t)$ in addition to its exponential factor. Indeed, the product and chain rules give at most $(C(k+1))^{C(k+1)}$ terms with at most $C(k+1)$ factors and at most $k+2$ derivatives in total. The same cost covers the square sum over multi-indices and inversion of a scalar bounded below in modulus by an inverse polynomial, by differentiating its product with its inverse.

On every complete reflected passage after $v$, the normal energy identity in the proof of~\autoref{cor:free-velocity-derivatives} gives a discarded factor in the difference of the endpoint squares. The divisor $w_A\cdot(\vb(t_e)-\vb(t_i))$ is bounded below by an inverse polynomial by~\autoref{prop:linear-depth}. For positive entrance speed the entire force is small, as on the Kasner segments. We therefore bound the sum of all differentiated velocity defects through order $J+1$ by
\be
 C\exp\big(C(J+3)\log t-\kappa_0(2+t)^{\delta\eta/2}\big)
\ee
for some $\kappa_0>0$. Here we used $\hsub(w)\gtrsim(2+v)^\eta$ and included the durations and the number of passages in the polynomial factor. {For $j\geq1$ the norm of the whole intervening product is at most $C(2+t)$ by~\autoref{cor:linear-radial-complete} and~\eqref{eq:euclidean-reflection-products}. The velocity identity in~\autoref{prop:joined} gives the second bound in~\eqref{eq:delayed-free}.}

\vskip.2cm
\noindent{{\bf 3.} \emph{The first derivative.}
For $X=\ehat_l\vb$ we apply~\autoref{prop:rolling-transverse-velocity} only from $v$ onwards, resetting the reflection count to zero at $v$. At every selected free time the differentiated Hamiltonian constraint contains an exponentially small factor, as in~\autoref{cor:free-velocity-derivatives}. The bound of Step~{\bf 2} therefore applies also to $G(\vb,X)$. The weights $1+q_j$ and $1/d_j$ grow at most polynomially by the passage count and~\eqref{eq:rolling-velocity-comparison}. Their products with the errors are smaller than any inverse power of $2+t$. Thus for every fixed $m>0$ we have
$\|X(t)\|_\infty\leq C\qnum(t)\bigl(\|X(v)\|_\infty+C_m(2+t)^{-m}\bigr)$.
This proves the first bound. Under the uniform fixed-order hypotheses we apply~\autoref{cor:free-velocity-derivatives} from the initial slice. Equivalently, once the original pointwise bounds and radius are fixed, the $j=0$ term alone is bounded by the full norm in~\eqref{eq:velocity-free-input} at the auxiliary radius of~\autoref{prop:velocity-input}. This last observation does not transfer the positive orders to a larger radius.}
\end{proof}

\paragraph{Summation of the normal speeds.}
When we differentiate the transfer over a complete reflection, a shear or torsion component multiplying the incoming speed can grow like $\qnum$. We include this weight in the sum.

\begin{proposition}[Incoming normal speeds weighted by the number of bounces]\label{lem:weighted-entrances}
Under the rolling, separation and squeezing hypotheses of~\autoref{lem:delayed-free}, let $l_i$ be the entrance times of the complete reflected passages against the walls $A_i$. For every fixed $m\geq0$ one has the following bounds uniformly up to the observation time
\bel{eq:weighted-entrances}
 \qnum(t)\lesssim 1+\min\big(\rho(t)^{1/3},\vatot(t,x_*)^{1/4}\big),\quad
 \sum_i\qnum(l_i)(\log l_i)^m |w_{A_i}\cdot\vb(l_i,x_*)|\leq C_m .
\ee
Here $\rho$ is evaluated at $x_*$ and the count includes the exits of direct passages. In particular $\qnum(t)\lesssim t^{1/6}$. For a sufficiently small fixed $d>0$, the number of complete reflected passages on $[t-dt/(1+\va_{\rm tot}^{\text{unit}}(t)),t]$ is bounded independently of $t$, where $\va^{\text{unit}}=\va/\rho$ on the reference line.
\end{proposition}

\begin{proof}
\noindent{\bf 1.} \emph{Counting the entrances.}
On $L\leq\rho<eL$ with $L$ large, consider two consecutive entrances at different walls $A,B$. At the first one the height of $A$ is at most $\fsub(\vatot)/3$. At the second it is at least $5\fsub(\vatot)/3$ by the ridge inequality~\eqref{eq:fundamental-rolling-pointwise}. Since $\vatot$ and $\fsub$ are nondecreasing, we obtain
\be
 w_A\cdot\big(\va^{\text{unit}}(l_{i+1})-\va^{\text{unit}}(l_i)\big)\geq\frac{5/e-1}{3L}\fsub(\vatot(l_i))\gtrsim L^{-1/2}.
\ee
Here we index all entrances in chronological order. We used $\vatot\geq\rho$ and $\fsub(y)\gtrsim\sqrt y$. The hyperbolic distance to the wall increases by at least a constant times $L^{-1/2}$ as well. Indeed the lower comparison value $\fsub(\vatot(l_i))/(3L)$ is bounded by~\eqref{eq:geometric-ridge-bounds}. The total hyperbolic length in this interval is at most one by~\eqref{eq:rolling-hyperbolic-length}.

For two successive entrances at the same wall, the speed at the intervening exit is positive by~\autoref{prop:linear-depth} and bounded below by an inverse polynomial in $L$ by~\eqref{eq:finite-passage}. On the intervening Kasner interval its change is smaller than every inverse power of $L$, since $2+t$ and $\rho$ bound each other by powers at late times. Thus the height has increased since exit. By the two switching levels of~\autoref{def:billiard-decomposition}, $\hsub$ has at least doubled between the entrances. There are at most $C\log L$ such pairs, including those separated from one another by changes of wall. This gives the preliminary count $\Obig(\sqrt L)$ per radial interval.

\vskip.2cm
\noindent{\bf 2.} \emph{The walls met on a short interval.}
Write $p=\va^{\text{unit}}(t)$ and take $w=t-d(2+t)/(1+p_{\rm tot})$. We prove that $[w,t]$ contains at most a dimensional constant of complete reflected passages when $d>0$ is sufficiently small. By the radial bounds~\eqref{eq:ann-radial} we have $\rho\asymp\sqrt{2+t}$ and $Y\asymp1$ on this interval. In that proof only a uniform bound for $(1+|\va|)\Phi_{2,\mathrm{rel}}$ is needed in~\eqref{eq:ann-logY}. Also $\rho^2\gtrsim\vatot^{3/2}$ gives $p_{\rm tot}\lesssim(2+t)^{1/6}$. The hyperbolic length on the interval is bounded by $Cd/(1+p_{\rm tot})$ by~\eqref{eq:rolling-hyperbolic-length}.

At each reflected minimum the height is $\Obig(\log t)$ by~\autoref{prop:linear-depth}. By Step~1 the jumps of the unfolded curve thus have total length $\Obig((2+t)^{-1/4}\log t)$. Discard the at most two passages crossing the ends. For the remaining reflections, now indexed from the first one, put $P_i=R_{A_i}\cdots R_{A_1}$, $P_0=\Id$. We identify wall forms with their $G$-dual vectors and set $\alpha_i=P_{i-1}^{-1}w_{A_i}$. Let $p_0$ be the normalized position at the first entrance. As in the proof of~\eqref{eq:rolling-whole-transport}, the unfolded curve passes within $\Obig((2+t)^{-1/2}\log t)$ of each plane normal to $\alpha_i$. Moreover $(p_0)_{\rm tot}\asymp p_{\rm tot}$, by the hyperbolic length bound applied to the original curve and $|\nabla_{\mathbb H}\log p_{\rm tot}|\leq1$. This last inequality follows by projecting $\barreV$ in~\eqref{barreV-def} onto the tangent plane. For $d$ small and $2+t$ large, the formula for the distance to a wall gives
\bse
\be
 |G(\alpha_i,p_0)|<\frac{1}{8(p_0)_{\rm tot}} .
\ee

We check that the $\alpha_i$ are distinct. At all these entrances we have
\be
 G(\alpha_i,\vb(l_1,x_*))=w_{A_i}\cdot\vb(l_i,x_*)+\Obig_{\nu_*}((2+t)^{-\nu_*})<0
\ee
for every fixed sufficiently large $\nu_*$. Indeed the reflection defects and the forces off the reflected passages are rapidly decreasing by the order-two estimates and the normal energy identity. We apply~\autoref{prop:joined} and~\eqref{eq:euclidean-reflection-products}, using the same polynomial bound for the inverse product by Lorentz invariance. The entrance speeds have an inverse polynomial lower bound. In particular two opposite normals cannot occur.

For completeness, every image of a simple normal has either all nonnegative or all nonpositive integer coordinates in the simple basis. To see the sign assertion, write a nonnegative image as $m w_A+\gamma$ with $\gamma$ involving only the other walls. Its squared length is two. The form $G$ is nonnegative on the span of the other walls, which is orthogonal to the causal edge $w^A$ by~\autoref{prop:chamber-future}. The other simple normals have nonpositive integral pairing with $w_A$ by~\eqref{wA-concrete-walls}. A negative new coefficient after reflection would require $m\geq1$ and $m+G(\gamma,w_A)\geq1$. Then
\be
 2=2m\big(m+G(\gamma,w_A)\big)+G(\gamma,\gamma)
\ee
forces $m=1$, $G(\gamma,w_A)=0$ and $G(\gamma,\gamma)=0$. Thus $\gamma$ is orthogonal to the other walls as well and vanishes. This proves the assertion by induction. Now $P_i\alpha_i=-w_{A_i}$, so to cross the same oriented normal again one must first change its sign by crossing $-\alpha_i$. This proves distinctness.

The vectors $\alpha_i$ have integral spatial coordinates by~\eqref{wA-concrete-walls}. A nonzero integral null vector $h$ satisfies
\be
 |G(h,p_0)|\geq |h_{\rm tot}|\big((p_0)_{\rm tot}-|p_0|\big)\geq\frac{1}{2(p_0)_{\rm tot}} .
\ee
\ese
Hence no difference of two of our normals is null. The squared length of that difference is a nonzero integer, so its norm $|\cdot|_{p_0}$ is at least one. All the normals lie in the ball of radius two for the same Euclidean norm. Disjoint balls of radius $1/2$ about them therefore give a uniform bound on their number.

\vskip.2cm
\noindent{\bf 3.} \emph{Summation.}
Each interval $t_{\rm d}\leq t\leq2t_{\rm d}$ is covered by $\Obig(t_{\rm d}^{1/6})$ intervals of length comparable to $t_{\rm d}^{5/6}$ to which Step~2 applies, counting at most two more passages per interval. At a direct entrance the normal component was positive on the preceding Kasner epoch, up to a rapidly decreasing error. The height there started at least at $2\hsub/3$ and ended at $\hsub/3$, at the respective times. Thus $\hsub$ increases by a factor bounded away from one on each such late epoch. Their total number is $\Obig(\log t)$. Summing the dyadic counts proves the bound on $\qnum$.

We can also count backwards from the actual position at time $t$. On each earlier block $t_{\rm d}\leq u<2t_{\rm d}$ up to $t$, monotonicity of $\vatot$ and~\eqref{eq:ann-radial} give $\va_{\rm tot}^{\text{unit}}(u)\lesssim \vatot(t,x_*)/\sqrt {t_{\rm d}}$. Using Step~{\bf 2} backwards from the right endpoint, we cover the block by at most $C(1+\vatot(t,x_*)/\sqrt {t_{\rm d}})$ short intervals. Since $\vatot(t,x_*)\gtrsim\sqrt {t_{\rm d}}$, the two coverings give
\bse
\be
 \qnum(t)\lesssim \log t+
 \sum_{t_{\rm d}\ {\rm dyadic},\,t_{\rm d}\leq t}\min\big(t_{\rm d}^{1/6},\vatot(t,x_*)/\sqrt {t_{\rm d}}\big)
 \lesssim 1+\vatot(t,x_*)^{1/4}.
\ee
We split the sum at $t_{\rm d}=\vatot(t,x_*)^{3/2}$. The logarithm accounts for all direct passages and is absorbed since $\vatot(t,x_*)\gtrsim\sqrt{2+t}$.

At an entrance the ratio $(w_{A_i}\cdot\va)/\rho$ is bounded by~\eqref{eq:geometric-ridge-bounds}. Resolving $\vb$ along $\va^{\text{unit}}$ and its orthogonal complement and using causality, we obtain
\be
 |w_{A_i}\cdot\vb(l_i,x_*)|\leq C\,Y(l_i)/\rho(l_i)\lesssim(2+l_i)^{-1/2}.
\ee
\ese
Thus the weighted sum on a dyadic interval is $\Obig_m(t_{\rm d}^{-1/6}(\log t_{\rm d})^m)$. This proves~\eqref{eq:weighted-entrances}.
\end{proof}

\begin{corollary}[A polylogarithmic bound on the number of bounces]\label{cor:logarithmic-bounce-count}
Under the hypotheses of~\autoref{lem:weighted-entrances}, suppose that for some $\beta>0$ the half sum of any two distinct wall heights on the reference line labelled $x_*$ is bounded below by $c\,\vatot/(\log\vatot)^\beta$ for large $\vatot$, with $c>0$. Without changing the switching thresholds, one has
\be
 \qnum(t)\lesssim 1+\bigl(\log t\bigr)^{1+\beta/2}.
\ee
\end{corollary}
\begin{proof}
By Step~{\bf 1} of~\autoref{lem:position-growth}, $\rho^2\gtrsim\vatot^2/(\log\vatot)^\beta$. Since $\vatot\lesssim 2+t$, we have $\va_{\rm tot}^{\text{unit}}\lesssim(\log t)^{\beta/2}$. On each block $t_{\rm d}\leq t<2t_{\rm d}$ the short intervals of~\autoref{lem:weighted-entrances} therefore have length at least $c't_{\rm d}/(\log t_{\rm d})^{\beta/2}$. Starting at the last time under consideration and working backwards, we cover the block with $\Obig((\log t_{\rm d})^{\beta/2})$ intervals, each containing a bounded number of reflected passages, including at most two crossing its endpoints. Direct passages contribute $\Obig(\log t)$ in total by Step~{\bf 3} of that proof. Summing over dyadic blocks and counting a possible unfinished bounce gives the result.
\end{proof}

This global bound suffices to sum rapidly decreasing errors. The stronger count condition~\eqref{eq:three-local-count} used for initial sequences in dimension $3$ involves only entrances already reached, including a possible last entrance without an exit. It is not a consequence of this global count for $\beta>2$.

\subsection{Spatial derivatives of the wall integrals}
\label{subsec:spatial-impulses}

\paragraph{The contribution to shear and torsion.}
For a bounce $[l_i,r_i]$ at the wall $A_i$, we denote by $I_i(v)$ the time integral of the active wall bracket $2C_{A_i}W_{A_i}$ from the entrance to time $v$. If the bounce is unfinished, we take $r_i$ to be the time of observation. Thus we set
\bel{eq:accumulated-impulse}
 I_i(v)=\int_{l_i}^v 2C_{A_i}(w)W_{A_i}(w)\,dw,\qquad l_i\leq v\leq r_i .
\ee
 To improve the first bound in~\eqref{eq:velocity-shifts}, we isolate the contribution $\mathcal D_{A_i,l_i}I_i(v)$ of the spatial derivatives of this integral to the shear or torsion. For a scalar $f$ we freeze the fields at $l_i$ and set all unlisted components to zero. The signs in~\eqref{Tij-Dij} and~\eqref{Tdom} give
\bel{eq:spatial-impulse-operator}
\begin{aligned}
 (\mathcal D_{1,l_i}f)_a{}^b
   &=-\delta_{a1}(\delta_{b(n-1)}\ve_n-\delta_{bn}\ve_{n-1})f,\\
 (\mathcal D_{m,l_i}f)^k{}_{ab}
   &=\delta_{k(m-1)}(\delta_{bm}\ve_a-\delta_{am}\ve_b)f,\qquad m\geq2 .
\end{aligned}
\ee
The first line acts in the shear equations, the second in the torsion equations. At a fixed observation time $t$ all norms below are taken on $\Mcal_t$ at $R=z(t)$. The outer derivative $\ehat$ also acts on the frozen fields. We sum the signed contributions before taking the norm and set
\bel{eq:impulse-gradient-sum}
 H(t)=\sup_{t_0\leq v\leq t}
 \Bigl\|\sum_{l_i\leq v}\ehat\big(\mathcal D_{A_i,l_i} I_i(\min(v,r_i))\big)
       \Bigr\|_{G^\infty_{s,R}} .
\ee

The equations for the shear and torsion contain first spatial derivatives of the wall integral $I_i$. When we estimate the first spatial derivatives of the solution, we therefore differentiate these terms once more, as in the signed sum~\eqref{eq:impulse-gradient-sum}. On a complete reflection, the leading term of $I_i(r_i)$ is $-u_i/C_i$, with $u_i=w_{A_i}\cdot\vb(l_i)$ and $C_i=C_{A_i}(l_i)$. Its second spatial derivatives involve both the second derivatives of the incoming velocity and those of the active coefficient. We thus need a bound for $\ehat\ehat\vb$ at free times. The last part of the proof obtains this bound by differentiating the reflection law at fixed times and summing the errors.

\begin{proposition}[Contributions of the spatial derivatives of the wall integrals]\label{prop:impulse-gradient}
For the vacuum solution in~\autoref{prop:velocity-input} with the rates of~\autoref{subsec:rolling-rates}, consider an interval on which the bootstrap bounds hold at $z=R_\infty$ with the gap and the two bounds~\eqref{eq:velocity-shifts} stated there. For $D_0$ sufficiently large after $p$ and $c$ sufficiently small, one has
\bel{eq:upper-propagation}
 \sum_{j+1\leq K(t)}[\ehat U(t)]_{j,z(t)}\leq C(2+t)^M(1+H(t)).
\ee
The exponent $M$ can be fixed before $p,p'$ and $D_0$. The constant is independent of $c$, the order of truncation and the endpoint. One may omit sufficiently late complete direct passages from~\eqref{eq:impulse-gradient-sum} and replace $I_i(r_i)$ on complete reflected passages by $-(w_{A_i}\cdot\vb)(l_i)/C_{A_i}(l_i)$ for all sufficiently late entrances. In a partial passage one uses $I_i(v)$ itself. At every free time $t$ one also has
\bel{eq:second-free-velocity}
 \|\ehat\ehat\vb(t)\|_{G^\infty_{s,z(t)}}\leq C(2+t)^{2/3}.
\ee
\end{proposition}

\begin{proof}
\noindent{\bf 1.} \emph{Transfer during one bounce.}
Write $\|\cdot\|$ for the full norm at $R$. In this proof an error is rapidly decreasing if its norm is $\Obig_{\nu_*}((2+l_i)^{-\nu_*})$ for every fixed $\nu_*>0$. By~\eqref{eq:velocity-full-tail} and the bootstrap bounds, the full norms of $U$ with up to three derivatives outside the sum are polynomially bounded. The homogeneous Gevrey seminorm of $\va$ at time $w\leq t$ is at most $CR(2+w)^p$ by splitting off one derivative. Thus the exponential factors of the discarded terms are preserved, as in Step~3 of~\autoref{prop:velocity-input}. The discarded terms with one further derivative are rapidly decreasing, since they use at most three derivatives outside the sum. The same holds with two further derivatives for the discarded frame equation, which has order one. Integration over a passage introduces at most a polynomial factor by~\eqref{eq:finite-passage}. On a fixed initial interval we use~\eqref{eq:finite-radius}.

Let $F$ collect $\vS,\vT$ and the two frame matrices. On a bounce write $J=\del_v I_i$. The equations in~\autoref{subsec:equations-dominant} have the form
\be
 \del_v F=J L_iF+\mathcal D_{A_i,v}J+\text{discarded terms},
\ee
where $L_i$ is the constant linear map multiplying the active rate. For the inverse frame the action is by multiplication on the opposite side with a minus sign. We have $L_i\mathcal D_{A_i,l_i}=0$. Indeed the gravitational map sends torsion to shear and vanishes on shear. In~\eqref{Tdom} the image of the symmetry derivative has upper index $m-1$ and one lower index $m$. Applying the algebraic part would require an upper index $m$ or two equal lower indices. Moreover the fields in $\mathcal D_{A_i,v}$ have only discarded evolution, since the symmetry operator never differentiates along $\ve_m$. We can therefore freeze them at $l_i$, even after one additional differentiation.

By the normal equation and the increment bound for the active coefficient, we obtain
\bse
\bel{eq:upper-primitive}
 2C_{A_i}(l_i) I_i(v)=w_{A_i}\cdot(\vb(v)-\vb(l_i))+\epsilon_i(v).
\ee
The error and its first derivative are rapidly decreasing. On a late bounce the wall conditions~\eqref{eq:rolling-coefficients} and the bound on $e^{\hstop}$ give $|C_{A_i}(l_i)|^{-1}\lesssim \log l_i$. Expanding about the value of the coefficient at each point gives the same bound for the full Gevrey norm of $1/C_{A_i}(l_i)$. In particular $I_i$ has polynomial norm. At a gravitational wall $L_i^2=0$. At a symmetry wall the action on each index has square zero and the actions on distinct indices commute. Thus $e^{I_i L_i}$ is polynomial in $I_i$. Variation of constants gives
\bel{eq:upper-transfer}
 F(v)=e^{I_i(v)L_i}F(l_i)+\mathcal D_{A_i,l_i}I_i(v)+\mathcal R_i(v).
\ee
\ese
The remainder and its first derivative are rapidly decreasing. In particular, differentiating the error from freezing the fields uses at most two derivatives of $J$. We treat the second derivative of the reflection defect separately in Step~4.

\vskip.2cm
\noindent{\bf 2.} \emph{The dependence on the incoming coefficient.}
Set $\ell_i=\log l_i$. On a complete reflected passage~\eqref{eq:upper-primitive} and the reflection estimate of Step~3 of~\autoref{prop:velocity-input} give the following identity up to errors that decrease rapidly together with their first derivatives
\be
 I_i(r_i)=-\frac{w_{A_i}\cdot\vb(l_i)}{C_{A_i}(l_i)} .
\ee
The norm of the numerator is at most $C|w_{A_i}\cdot\vb(l_i,x_*)|$. Indeed its spatial oscillation is rapidly decreasing, its homogeneous Gevrey seminorm is at most $CR(2+l_i)^p$, and $|w_{A_i}\cdot\vb(l_i,x_*)|\gtrsim(2+l_i)^{-2}$ by~\autoref{prop:linear-depth} and~\eqref{eq:finite-passage}. By the free velocity bound~\eqref{eq:velocity-free-input} we obtain
\be
 \|I_i(r_i)\|\lesssim\ell_i |w_{A_i}\cdot\vb(l_i,x_*)|,\qquad \|\ehat I_i(r_i)\|\lesssim\ell_i\qnum(l_i)+\ell_i^2|w_{A_i}\cdot\vb(l_i,x_*)| \|\ehat F(l_i)\| .
\ee
Here only the derivative of the denominator involves $\|\ehat F(l_i)\|$. Complete direct passages contribute rapidly decreasing terms since the active height stays above its entrance value.

Differentiate~\eqref{eq:upper-transfer} at exit and subtract $\ehat F(l_i)$ and $\ehat(\mathcal D_{A_i,l_i}I_i(r_i))$. Since $\|F(l_i)\|\lesssim\qnum(l_i)$ by~\eqref{std-rolling-zero} and the bound on the homogeneous Gevrey seminorm, the remaining norm is at most
\be
 C\ell_i\qnum(l_i)^2+C\qnum(l_i)\ell_i^2|w_{A_i}\cdot\vb(l_i,x_*)| \|\ehat F(l_i)\| .
\ee
The coefficient of $\|\ehat F(l_i)\|$ is summable by~\autoref{lem:weighted-entrances}. We telescope the differentiated equations, including the integrable discarded forces on the Kasner epochs. We retain the signs in the partial sums of~\eqref{eq:impulse-gradient-sum}. Since the number of passages is polynomially bounded, the discrete Gronwall inequality yields
\bel{eq:upper-free-F}
 \sup_{v\leq t,\ v\ {\rm free}}\|\ehat F(v)\|
 \leq C\big((2+t)^{M_1}+H(t)\big)
\ee
for a fixed $M_1$. For $n\geq4$ the terms $\mathcal D_{A_i,l_i}I_i$ have zero projection onto every active coefficient by the restrictions on the shear and torsion indices in~\eqref{eq:spatial-impulse-operator}. They can affect a later active coefficient only through a further transfer or a discarded term.

\vskip.2cm
\noindent{\bf 3.} \emph{Position and velocity during a passage.}
At a free time, the position identity of~\autoref{prop:joined} transports the derivative of each displacement by a single product bounded by $C(2+t)$ by~\eqref{eq:euclidean-reflection-products}. By~\autoref{prop:single-wall-endpoints}, up to a rapidly decreasing error the differentiated displacement on a reflected passage is
\be
 \Bigl(\frac{\ehat C_{A_i}}{C_{A_i}}-\frac{\ehat\mu}{\mu}\Bigr)(l_i)w_{A_i}.
\ee
Indeed $\mu^{-1}$ is polynomially bounded by the normal speed estimate, and the endpoint and integrated errors in that proposition contain an exponentially small factor. At a reflected entrance $\mu^2(l_i)=(w_{A_i}\cdot\vb(l_i))^2+4C_{A_i}(l_i)^2W_{A_i}(l_i)$. Thus $\ehat\mu$ is, up to a rapidly decreasing error, $-w_{A_i}\cdot\ehat\vb(l_i)$ there. Using~\eqref{eq:upper-free-F} and~\eqref{eq:velocity-free-input} gives a bound $C(2+t)^{M_2}(1+H(t))$ for $\|\ehat\va\|$ at all free times.

Consider now the part of a bounce from its entrance $l_i$ to the current time. If the reference height stays above $\hsub(l_i)/6$, we integrate the discarded and active forces directly since all are rapidly decreasing. Otherwise the drop from the entrance height and~\eqref{eq:finite-passage} give $|w_{A_i}\cdot\vb|\gtrsim(2+l_i)^{-2}$ somewhere on the reference line labelled $x_*$. The spatial fluctuation estimate and the identity for $\del_v(\mu^2)$ then give $\mu\gtrsim(2+l_i)^{-2}$ throughout this interval on the spatial ball $\Mcal_t$. The homogeneous Gevrey seminorm of $\mu^2$ is $o((2+l_i)^{-4})$ for $D_0$ large after $p$. Expansion about the order-zero value thus gives polynomial bounds for $\mu$ and its inverse, with fixed exponents. The identities of~\autoref{prop:linear-local-trajectories} give
\be
 \ehat\mu(v)=\ehat\mu(l_i)+\Obig_{\nu_*}((2+l_i)^{-\nu_*}),\qquad
 \ehat X(v)=\ehat X(l_i)+(v-l_i)\ehat\mu(l_i)+\Obig_{\nu_*}((2+l_i)^{-\nu_*}).
\ee
For every fixed $\nu_*>0$ the two remainders have the indicated norm bound. At entrance we have
\be
\ehat X=\frac{w_{A_i}\cdot\ehat\vb}{\mu}+\frac{w_{A_i}\cdot\vb}{\mu}\bigl(w_{A_i}\cdot\ehat\va-\frac{\ehat C_{A_i}}{C_{A_i}}\bigr).
\ee
Differentiating $w_{A_i}\cdot\vb=\mu\tanh X$ now costs only polynomial factors since $\tanh X=(w_{A_i}\cdot\vb)/\mu$. The tangential acceleration is rapidly decreasing. Integrating $\del_v\va=\vb$ gives the same type of bound for the position, without division by $w_{A_i}\cdot\vb$ at the turn. Finally~\eqref{eq:upper-primitive} bounds $\ehat I_i(v)$ by a fixed polynomial times $1+H(t)$, and~\eqref{eq:upper-transfer} gives~\eqref{eq:upper-propagation} since $\ehat(\mathcal D_{A_i,l_i} I_i(v))$ is the difference of two partial sums in~\eqref{eq:impulse-gradient-sum}. All polynomial exponents here come from order-zero bounds, the inverse speed bound, the length of a passage and the count. The powers depending on $p,p'$ or $D_0$ occur only in errors with exponential decay.

\vskip.2cm
\noindent{\bf 4.} \emph{Two derivatives at a complete passage.}
At a free time $v$ let $E$ be the increment of $\vb$ over a Kasner segment ending there. At a complete passage let $E$ denote either the defect in the velocity reflection or the error in replacing $I_i(r_i)$ by $-(w_{A_i}\cdot\vb)(l_i)/C_{A_i}(l_i)$. For a direct passage we take the velocity increment or the integral itself. Write $\widetilde t_{\rm in}$ for two plus the starting time of the segment or passage. We show that
\bel{eq:second-free-defects}
 \|\ehat\ehat E\|_{G^\infty_{s,R}}\leq C_{\nu_*} \widetilde t_{\rm in}^{-\nu_*}\qquad(\nu_*>0)
\ee
uniformly in $c$. The end time is polynomial in $\widetilde t_{\rm in}$ by~\eqref{eq:finite-passage}.

For the order-zero term in this norm we differentiate the force, the normal energy identity and~\eqref{eq:upper-primitive} twice. All errors contain a discarded factor, and at most four derivatives occur. The fixed orders in~\eqref{eq:velocity-shifts} cover them at late times. For the full norm the same argument gives a bound $C_{\nu_*} c^{-1}\widetilde t_{\rm in}^{-2\nu_*}$ for every fixed $\nu_*$. Indeed the proof of~\eqref{eq:velocity-full-tail} bounds the sum for $\ehat\ehat\ehat U$ even with an additional factor $(1+j)^s$, since the terms above the cutoff decay exponentially in $j$ and $K$ grows at most polynomially. One more derivative at the local radius introduces at most a factor of $c^{-1}$ times a polynomial. At most one fourth derivative occurs in a product. In the reflection formula, differentiation of the inverse of the difference of the normal speeds requires only two derivatives.

For the homogeneous Gevrey seminorm of $\ehat\ehat E$ we can also argue directly, without using the decay. The endpoint formulas for the velocity defect and the defining integral for $I_i$ use no spatial derivatives. Thus the norms through three spatial derivatives are bounded by a fixed polynomial $C\widetilde t_{\rm in}^m$ by the bootstrap bounds and~\eqref{eq:velocity-full-tail}. We obtain
\be
 \|\ehat\ehat E\|_{\dot{G}^\infty_{s,R}}
 \leq \min\big(Cc\widetilde t_{\rm in}^m,C_{\nu_*} c^{-1}\widetilde t_{\rm in}^{-2\nu_*}\big)
 \leq C_{\nu_*}' \widetilde t_{\rm in}^{m/2-\nu_*}.
\ee
Since $\nu_*$ is arbitrary this proves~\eqref{eq:second-free-defects}. The frozen fields and their first derivatives have polynomial bounds, so summation justifies the substitution in~\eqref{eq:impulse-gradient-sum} with a bounded error. Applying~\autoref{prop:joined} at fixed times to the twice differentiated velocity and using~\eqref{eq:euclidean-reflection-products} for each full product now gives the free velocity estimate. Indeed the errors are summable by the spacing of the entrances, the initial norm is bounded by the data, and $\vatot\lesssim(2+t)^{2/3}$ by~\eqref{eq:squeezing-global-ridge}.
\end{proof}

\paragraph{The highest orders already admitted.}
At the highest orders in~\eqref{eq:velocity-shifts} we exploit the decreasing radius on a final interval determined by the normalized position. It contains only boundedly many reflections by~\autoref{lem:weighted-entrances}.

\begin{lemma}[Decay of the sum over high orders in the pointwise Gevrey norm]\label{lem:last-window}
In the setting of~\autoref{prop:impulse-gradient}, for $J(t)=\lceil(1+\va_{\rm tot}^{\text{unit}}(t))(\log t)^2\rceil$ and every fixed $\nu_*>0$, at late times one has
\bel{eq:last-window}
 \sum_{j\geq J(t)}[\ehat^\nu U(t)]_{j,z(t)}\leq C_{\nu_*}(2+t)^{-\nu_*},
 \qquad 0\leq\nu\leq2 .
\ee
For $2+t\geq1/c$ this holds also for $\nu=3$. For all $c$ the same estimate holds for the sum inside~\eqref{eq:impulse-gradient-sum}, including the derivative displayed there, uniformly in $v$. The constants and the starting threshold are independent of $c$ and the endpoint.
\end{lemma}

The order $J(t)$ concerns only the proof. It is $\Obig((2+t)^{1/6}(\log t)^2)$, and only $\Obig((\log t)^2)$ where the normalized position ranges in a compact set. In particular $K(t)\gtrsim\sqrt{2+t}$ by~\eqref{eq:finite-passage}, and we keep the cutoff~\eqref{eq:maximum-pointwise-order} on both sides of each exit.

\begin{proof}
\noindent{\bf 1.} \emph{The last passages.}
Take $w=t-d(2+t)/(1+\va_{\rm tot}^{\text{unit}}(t))$ as in Step~2 of~\autoref{lem:weighted-entrances}. {If $w<t_0$, start at $t_0$ instead. For the scaled data the fixed initial Gevrey radius dominates $e^{\theta_0}z(t)$ at late starts, with polynomial initial norm. For a fixed $t_0$ this case disappears at late times.} On $[\max(w,t_0),t]$ keep only the portions of bounces on which the reference height reaches a value below $(2+t)^{\eta/3}$, including each such bounce from its entrance up to the exit or the current time, whichever comes first. Every complete passage so selected is reflected by~\autoref{prop:linear-depth}, since on a direct passage the height never falls below its entrance value. There are thus a bounded number of selected portions, including at most two cut by the endpoints. On their complement the forces in the free equations are exponentially small. Indeed the oscillation of each height is exponentially small by the diameter of the ball and the polynomial derivative bounds. On a selected portion the entrance satisfies $2+l_i\gtrsim\sqrt{2+t}$ by~\eqref{eq:finite-passage}. The drop from $\hsub(l_i)/3$ gives $\mu\gtrsim(2+t)^{-2}$ throughout the portion, as in Step~3 of~\autoref{prop:impulse-gradient}.

\vskip.2cm
\noindent{\bf 2.} \emph{Propagation of a weighted sum.}
Take $R=z(t)$ on $\Mcal_t$. We first consider $c\geq(2+t)^{-L}$ for an arbitrary fixed $L\geq1$. For this proof only, multiply the order $j$ term in the norm at $R$ by
\be
 \exp\big(\theta\min(j,J(t))\big),\qquad
 0\leq\theta\leq\theta_0=\frac{dD_0}{1+\va_{\rm tot}^{\text{unit}}(t)} .
\ee
The product inequality is unchanged by subadditivity of $\min(j,J(t))$. At $w\geq t_0$ the weighted sum is bounded by the norm at $z(w)$ since $\log(z(w)/R)\geq\theta_0$. The extra factor is everywhere bounded by $\exp(C(\log t)^2)$. Thus the discarded terms, including any fixed number of derivatives, are rapidly decreasing even in this sum. Indeed the unweighted estimates at $R$ have an exponential factor $\exp(-c_1(2+t)^{\eta/3})$ for some $c_1>0$. Each fixed shift costs at most a polynomial by $1/c\leq(2+t)^L$, the polynomial growth of $K$ and the exponentially decreasing majorant in the proof of~\eqref{eq:velocity-full-tail}. The same argument applies to the free forces on the complement in Step~1.

We propagate polynomial bounds for the weighted sums of $U$, allowing $\theta$ to decrease by a fixed factor at each of the boundedly many steps. On the free portions we simply integrate. At the start $v_0$ of a selected portion suppose the weighted sum is at most $C(2+t)^m$. At $\theta=0$ the terms of orders $j\geq1$ for $\va,\vb$ and the active coefficient sum to at most $CR(2+t)^p$ by~\eqref{eq:velocity-shifts} and~\eqref{eq:velocity-full-tail}. By H\"older's inequality at $\lambda\theta$, $0<\lambda<1$, their sum is at most
\be
 C(R(2+t)^p)^{1-\lambda}(2+t)^{m\lambda}.
\ee
Consequently we can make it at most $(2+t)^{-P}$, for a fixed sufficiently large $P$ depending only on the order-zero estimates and the inverse speed bound. We choose $D_0>p+P+1$ first and then $\lambda$ small enough for the given $m$. No increase of $D_0$ depending on $m$ is required.

For the portion starting at $v_0$ we compare the normal velocity and the integral with those of the profile frozen at $v_0$, given by
\be
 w_A\cdot\vb_{\rm fro}(v)=\mu(v_0)\tanh\big(X(v_0)+(v-v_0)\mu(v_0)\big),\qquad I_0(v)=\frac{w_A\cdot(\vb_{\rm fro}(v)-\vb(v_0))}{2C_A(v_0)} .
\ee
The homogeneous Gevrey seminorms of $\mu$ and $X$ at $v_0$ are bounded by $(2+t)^{-P}$ times a fixed polynomial. Indeed the series for the square root and the inverse use $\mu^{-1}\lesssim(2+t)^2$ and $|C_A|^{-1}\lesssim\log t$. For $X$ we use the differential formula in Step~3 of~\autoref{prop:impulse-gradient}. In the sum over orders $j\geq1$ we can separate one derivative of a composition and restore it after multiplication without losing a derivative. More explicitly, we keep the point values fixed, multiply all spatial derivatives of order at least one by a common scalar in $[0,1]$ and integrate the differential formula with respect to that scalar. The product rule for ordered multi-indices gives the same majorant. Thus for $P$ sufficiently large the positive sum for the argument of $\tanh$ is small and we use its Taylor series in a fixed strip about the real axis.

The differences from $w_A\cdot\vb_{\rm fro}$ and $I_0$ are rapidly decreasing at $R$ with each fixed number of derivatives, by the identities for $\del_v\mu,\del_v X$ and~\eqref{eq:upper-primitive}. In this comparison we use the small unweighted positive sums of $\va,\vb$ and the active coefficient throughout. The other components of $F$ enter the transfer linearly and require only polynomial bounds. The errors have the exponential factor of Step~2, hence the same conclusion for the weighted sum. To take a fixed number of derivatives of the input at $v_0$ we may decrease $\lambda$ once more. Through $K$ the shift costs a polynomial and beyond $K$ the majorant in~\eqref{eq:velocity-full-tail} absorbs the extra factor. We thus recover polynomial weighted sums for the velocity, the position by integration and the other fields by~\eqref{eq:upper-transfer} starting at $v_0$. Here the derivative in $\mathcal D_{A,v_0}$ requires one such shift.

For~\eqref{eq:impulse-gradient-sum} we split a crossing integral at $w$ if $w>t_0$. The past portions are bounded at $z(w)$ by a polynomial. On the remaining portions we use the same comparison with up to two derivatives of the primitive, keeping the fields frozen at the original entrance. If it precedes $w$ they are already controlled at $z(w)$. All other contributions after $w$ have the exponential decay of Step~2. These bounds are uniform in the time at which we stop the sum.

\vskip.2cm
\noindent{\bf 3.} \emph{Summation.}
After a bounded number of steps we still have $\theta\geq c_L\theta_0$ with $c_L>0$ independent of $c,t$. The sums from $J(t)$ onwards at $R$ are therefore bounded by a polynomial times $\exp(-c_LdD_0(\log t)^2)$. To shift through $j+\nu\leq K(t)$ costs at most $(K(t)^s/R)^\nu$, a polynomial. For $j+\nu>K(t)$ we use~\eqref{eq:velocity-full-tail}.

\vskip.2cm
\noindent{\bf 4.} \emph{Uniformity for small $c$.}
There is a complementary estimate for $0\leq\nu\leq2$. By moving one derivative outside the sum we obtain
\be
 \sum_{j\geq1}[\ehat^\nu U]_{j,R}
 \leq R\sum_{j\geq0}[\ehat^{\nu+1}U]_{j,R}
 \leq Cc(2+t)^{\max(p,p')}.
\ee
The same argument for the expression inside~\eqref{eq:impulse-gradient-sum} gives a bound $Cc(2+t)^{m}$ for its homogeneous Gevrey seminorm. Indeed one more derivative there requires at most three derivatives of $U$ in the integrand and two on the frozen fields. We apply~\eqref{eq:velocity-shifts} and~\eqref{eq:velocity-full-tail} at each earlier time and integrate over disjoint intervals. The power $m$ is independent of $L$. Taking $L>\nu_*+\max(m,p,p',1)$ covers the remaining case $c<(2+t)^{-L}$ and proves the lemma.
\end{proof}

\subsection{Transfer of derivatives with an omitted wall}
\label{subsec:active-transfer}

\paragraph{Transfer of derivatives between walls.}
Only $\mathcal D_{A_i,l_i}I_i(v)$ in~\eqref{eq:upper-transfer} introduces an extra derivative. Before differentiation, the indices in the shear and torsion equations determine which reflections can transmit it to another active coefficient.

\begin{lemma}[Transfers between shear and torsion when a wall is absent]\label{lem:absent-wall}
Let $\epsilon_i$ be the coordinate forms and $\xi=\sum_i\epsilon_i$. Assign the following linear forms to the components of the shear and torsion:
\bel{eq:slot-weights}
 \vS_i{}^j\ \longmapsto\ \epsilon_j-\epsilon_i,\qquad
 \vT^k{}_{ij}\ \longmapsto\ \xi+\epsilon_k-\epsilon_i-\epsilon_j .
\ee
Fix $B\in\{1,\ldots,n-1\}$. In the global variables, take the components for which the coefficient of $w_B$ in this basis expansion is zero. On passages at walls $A\ne B$ this list contains $C_A$, is closed under the algebraic part of~\eqref{eq:upper-transfer} and receives no term from $\mathcal D_{A,l_i} I_i$. These assertions apply to the displayed terms of the transfer, with the remainder estimated separately.
\end{lemma}

\begin{proof}
The form of $C_A$ is $w_A$ by~\eqref{wA-concrete-walls}. Each nonzero action of $L_A$ on a shear or torsion component subtracts $w_A$ from its form. Indeed for a symmetry wall the index change in~\eqref{Tdom} or in the shear equation subtracts $\epsilon_m-\epsilon_{m-1}$. In~\eqref{Tij-Dij} the change from torsion to shear subtracts $\xi+\epsilon_1-\epsilon_{n-1}-\epsilon_n$, also for the traces since $\vT_l$ has form $\xi-\epsilon_l$. The frame equations have no algebraic input into this list. Thus the coefficient of $w_B$ does not change.

An output of $\mathcal D_{A,l_i}$ involving $\ve_l$ has form $\xi-\epsilon_l-w_A$. By telescoping the symmetry walls we have
\bel{eq:derivative-walls}
 \xi-\epsilon_l=\sum_{m=1}^{n-1}w_m+\sum_{m=l+1}^n w_m .
\ee
The coefficient of $w_B$ in the output is at least one. Hence all these terms disappear from the indicated equations. Since $I_i$ at a complete reflected exit depends to leading order only on the incoming velocity and $C_A$, differentiating its quotient never requires another component of the shear or torsion.
\end{proof}

\paragraph{Estimates along consecutive passages.}
Consider an entrance at time $t$ and a free time $v\leq t$. Form the ordered list of labels of the complete reflected passages between $v$ and $t$, followed by the label of the entrance at $t$. We include this last label even if the solution has yet to reach the corresponding exit. A direct passage preceding $t$ contributes to the errors. We now show that an arbitrarily long portion omitting a wall in~\eqref{eq:derivative-walls} requires no additional derivative of the active coefficients within that portion.

\begin{proposition}[Propagation of the active coefficient when the omitted wall changes]\label{prop:two-groups}
In the setting of~\autoref{prop:impulse-gradient}, write $A(v)^{-1}\lesssim(2+v)^D$ for the inverse radius factor in $z=cA$. Fix $\delta>0$ with $\delta\max(1,D,p,p')<1$. At a late entrance time $t$ let $v$ be the last Kasner start with $2+v\leq(2+t)^\delta$. Suppose the list from $v$ through the entrance at $t$ splits into $g$ consecutive groups, each omitting some wall among $1,\ldots,n-1$. The omitted wall may vary from group to group.

For the active coefficient at $t$ one has
\bel{eq:two-groups}
 \sum_{\nu=1}^2\|\ehat^\nu C_A(t)\|_{G^\infty_{s,z(t)}(\Mcal_t)}
 \leq C_g(2+t)^{m_g}
 \qquad\text{if }g\leq2\text{ or }(2+t)\geq1/c.
\ee
For each fixed $g$ this bound holds for all $c$ after restricting the sum to $j\geq j_g$ for some fixed $j_g$. It also holds for the terms with $j+\nu+g-1\leq4+\lfloor n/2\rfloor$. The exponent $m_g$ is independent of $\delta,p,p',D,D_0$. The threshold $j_g$ may depend on these parameters. The constants are uniform in $c$ and the endpoint.
\end{proposition}

\begin{proof}
\noindent{\bf 1.} \emph{The earlier free time.}
We set $m_{\rm Sob}=1+\lfloor n/2\rfloor$. By~\eqref{eq:finite-passage}, $2+v\gtrsim(2+t)^{\delta/2}$. We work throughout on $\Mcal_t$ at $R=z(t)$. First take $c\geq(2+t)^{-L}$ with $L>\max(p,p',1)$ fixed. To estimate the sum over $j\geq J$ at the same time we multiply the summand of order $j$ at $R$ by $(2+t)^{\lambda\min(j,J)}$ for a fixed integer $J\geq0$, initially with $\lambda=1$. The product inequality is unchanged. We keep all polynomial degrees independent of $J$, allowing the late threshold to depend on $J$. Here we take $D_0$ sufficiently large after $p$, in particular $D_0>\max(19/3,p+3)$ so that $(2+t)^{4+1/3-D_0}\log t=o((2+t)^{-2})$ and $R(2+t)^p=o((2+t)^{-3})$.

For any fixed number of additional derivatives, every discarded term after $v$ is rapidly decreasing in $2+t$. The shifts cost a polynomial by the argument of~\autoref{lem:last-window}, whereas the discarded factors are bounded by $C\exp(-\kappa_0(2+t)^{\delta\eta/2})$ for some $\kappa_0>0$. This applies to the free forces, direct passages, the remainders in~\eqref{eq:upper-transfer} and the errors in the completed quotient and velocity reflection formulas. In the last two estimates the inverse of the difference of the normal speeds has polynomial bounds with these shifts by the argument of~\eqref{eq:second-free-defects}. Even multiplication by $(2+t)^J$ preserves the rapid decrease.

At $v$ the sums through three outside derivatives are at most $C(2+t)$ by~\eqref{eq:velocity-shifts},~\eqref{eq:velocity-full-tail} and the choice of $\delta$. For any fixed $k$ the bounds through $k$ derivatives are at most
\be
 C_k(2+t)\Big(\frac{2+t}{c}\Big)^{(k-3)_+}.
\ee
Indeed $z(v)^{-1}\lesssim(2+t)/c$ and $R/z(v)\lesssim(2+t)^{1-D_0}$. This ratio absorbs the factorial quotients from the shifts even with the extra factor $(2+t)^{\min(j,J)}$. Applying~\autoref{prop:joined} with the full products~\eqref{eq:euclidean-reflection-products} costs at most one further power of $2+t$ for the velocity at subsequent free times.

\vskip.2cm
\noindent{\bf 2.} \emph{Estimation within one group.}
Write $F$ for the shear, torsion and frame matrices as in~\eqref{eq:upper-transfer}. For a group omitting $B$ let $F_B$ be the list in~\autoref{lem:absent-wall}. We first propagate bounds for $F_B$ by induction on the outside order $h=1,\ldots,k$. We allow polynomials in $2+t$ and $1/c$ whose degrees depend only on $k$, the preceding degrees and the fixed rates. At order zero we first check that the extra weights preserve the bounds used in~\autoref{prop:impulse-gradient}. Write $\|\cdot\|_+$ for the weighted sum over orders $j\geq1$ and $\ell_i=\log l_i$. At $v$ we have $\|U(v)\|_+\lesssim(2+t)^{3-D_0}$ by the radius ratio. Thus $\|\vb\|_+\lesssim(2+t)^{4-D_0}$ at all free times by Step~1.

Suppose $\|F_B\|_+\leq(2+t)^{-3}$ at the start of the group. As long as $\|F_B\|_+\leq(2+t)^{-2}$, expanding $1/C_i$ in the leading term of $I_i(r_i)$ gives
\be
 \|I_i(r_i)\|_+
 \lesssim \ell_i(2+t)^{4-D_0}+\ell_i^2|w_{A_i}\cdot\vb(l_i,x_*)|\,\|F_B(l_i)\|_+ .
\ee
Here and in this step rapidly decreasing errors can be included in the first term. By~\autoref{lem:absent-wall} the term $\mathcal D_{A_i,l_i}I_i$ drops out. Expanding the polynomial exponential in~\eqref{eq:upper-transfer} gives
\be
 \|F_B(r_i)\|_+\leq
 (1+C\qnum(l_i)\ell_i^2|w_{A_i}\cdot\vb(l_i,x_*)|)\,\|F_B(l_i)\|_+
 +C\qnum(l_i)\ell_i(2+t)^{4-D_0}.
\ee
By~\eqref{eq:weighted-entrances} the sum of the additive terms is $\Obig((2+t)^{4-D_0+1/3}\log t)$ and the resulting bound is strictly below $(2+t)^{-2}$ for large $2+t$, including the discarded terms between passages. This proves the assertion by induction over the selected times.

With $\|\cdot\|$ now denoting the full weighted sum, we differentiate $I_i(r_i)$ and obtain the following bound for some such polynomial $P_h$
\be
 \|\ehat^h I_i(r_i)\|
 \leq P_h(2+t,1/c)+C\ell_i^2|w_{A_i}\cdot\vb(l_i,x_*)|\,\|\ehat^h F_B(l_i)\| .
\ee
Only the term with all $h$ derivatives on the same denominator factor requires order $h$ of $F_B$. Its coefficient is bounded by the incoming normal component times $C_i^{-2}$. The velocity derivatives have the bound of Step~1. Each split product uses lower orders of $F_B$.

The undifferentiated exponential differs from the identity by $\Obig(\ell_i|w_{A_i}\cdot\vb(l_i,x_*)|)$. Its top derivative contains $e^{I_iL_i}L_i\ehat^h I_i$. Hence the coefficient multiplying the old norm in the next bound is at most
\be
 1+C\qnum(l_i)\ell_i^2|w_{A_i}\cdot\vb(l_i,x_*)| .
\ee
The additive terms are bounded by a fixed polynomial. The sum in~\eqref{eq:weighted-entrances} and the polynomial count prove the induction, with no restriction on the length of the group.

\vskip.2cm
\noindent{\bf 3.} \emph{Change of the omitted wall.}
Starting with $k=g+1$, we have bounded the integrals $I_i(r_i)$ of the first group through order $k$. The frame equations contain no term in $\mathcal D_{A_i,l_i}I_i$. Their derivatives through order $k-1$ therefore obey polynomial bounds by the same summation. The term $\mathcal D_{A_i,l_i}I_i(r_i)$ in the full shear and torsion equations through order $k-1$ uses only these frame derivatives and the $k$ derivatives of the primitive just obtained. We sum the equations in increasing order through $k-1$, with coefficient $1+C\ell_i|w_{A_i}\cdot\vb(l_i,x_*)|$ at unchanged order. Thus every component enters the next group with $k-1$ derivatives controlled. The weighted sum of $F$ itself is then at most $C(2+t)^m$ since $1/c\leq(2+t)^L$, with $m$ independent of $J$. Without the extra weights the sum over $j\geq1$ is at most $CR(2+t)^p$ by~\eqref{eq:velocity-shifts} and~\eqref{eq:velocity-full-tail}. By H\"older's inequality, replacing $\lambda$ by $\lambda\theta$ bounds this sum by
\be
 C(R(2+t)^p)^{1-\theta}(2+t)^{m\theta}\leq(2+t)^{-3}
\ee
for some fixed $\theta>0$ independent of $J$. This starts the next group. Repeating this argument leaves two derivatives for Step~2 in the last group, which contains the label at $t$. For $g\leq2$ the polynomial estimates in Steps~1--3 require no negative power of $c$, since $k\leq3$. For $2+t\geq1/c$ each such power costs at most the corresponding power of $2+t$.

\vskip.2cm
\noindent{\bf 4.} \emph{Fixed derivatives and the sum over $j\geq J$.}
For all $c$ we can instead run Steps~1--3 with spatial suprema alone, starting with $k=j+\nu+g-1\leq m_{\rm Sob}+3$. The discarded equations require at most $k+2$ derivatives of $U$, covered by~\eqref{eq:velocity-shifts}. In freezing the fields of $\mathcal D$ we use that their discarded evolution has order one. At $v$ the fixed derivatives cost at most $C(2+t)$, so this proves the fixed-order assertion. When $c<(2+t)^{-L}$ the terms of orders $j\geq1$ for $\nu\leq2$ sum to at most $Cc(2+t)^{\max(p,p')}$ by Step~4 of~\autoref{lem:last-window}. This also finishes the case $g\leq2$.

It remains to consider $c\geq(2+t)^{-L}$. At the last entrance the weighted sums through two outside derivatives are at most $C(2+t)^{m'}$ with $\lambda\geq\lambda_g>0$, where $m'$ and $\lambda_g$ may depend on $L$ but are independent of $J$. Choose $j_g=J$ with $\lambda_g J>m'$. Removing the extra weight gives a uniform bound for the sum over $j\geq J$.
\end{proof}

\subsection{Second derivatives of the incoming coefficients}
\label{subsec:incoming-derivatives}

\paragraph{First derivatives of the incoming normal velocity and the wall integral.}
When we differentiate $1/C_{A_i}(l_i)$ in the leading term of $I_i(r_i)$, we retain the small factor $|w_{A_i}\cdot\vb(l_i,x_*)|$ on the reference line. For derivatives of the numerator we first sum over the returns to each wall. For complete reflections with sufficiently late entrances we write
\be
 C_i=C_{A_i}(l_i),\quad f_i=-\frac{w_{A_i}\cdot\vb(l_i)}{C_i},\quad
 q_i=\qnum(l_i),\quad \ell_i=\log l_i.
\ee
Here $w_{A_i}\cdot\vb(l_i)$ is a function on the spatial ball $\Mcal_t$, with value $w_{A_i}\cdot\vb(l_i,x_*)$ on the reference line. We take all norms at $R=z(t)$ on $\Mcal_t$. As in~\eqref{eq:upper-transfer}, $F$ collects the shear, torsion and the two frame matrices. We denote by $\Pi$ the coordinate projection keeping the components that define the wall coefficients and the entries of both matrices. For $n\geq4$ one has $\Pi\mathcal D_{A_i,l_i}=0$.

\begin{lemma}[Sums of derivatives of the incoming normal velocities and the entry quotients $f_i$]\label{lem:impulse-mixed}
In the setting of~\autoref{prop:impulse-gradient}, for $4\leq n\leq9$ and each wall $A$, one has for every prefix of the list of complete reflected passages
\bel{eq:velocity-return-cost}
 \Bigl\|\sum_{i\leq j,\ A_i=A}w_A\cdot\ehat\vb(l_i)\Bigr\|_{G^\infty_{s,R}}
 +\Bigl\|\sum_{i\leq j,\ A_i=A}\mathcal D_{A,l_i}f_i\Bigr\|_{G^\infty_{s,R}}
 \lesssim q_j .
\ee
Multiplying each summand by a fixed polynomial in the entries of the frame matrices at $l_i$ and by $C_i^{-m}$, for a fixed integer $m\geq0$, one may replace the right-hand side by $C_m q_j\ell_j^{m+1}$, with the constant also depending on the polynomial.
Keeping the bounds for the other components, one may replace the first line of~\eqref{std-rolling-zero} at free times by $C\qnum^{\gamma_{\rm b}}$, $1\leq\gamma_{\rm b}<2$. One calls $\gamma_{\rm b}$ the \niceword{growth exponent in the number of bounces}. Inside a bounce a polynomial bound on these components suffices, with the same order-two and shifted bounds. Then the first sum in~\eqref{eq:velocity-return-cost} is still bounded by $Cq_j$, and the second by $Cq_j^{\gamma_{\rm b}}$. The same multiplier estimate holds with $q_j^{\gamma_{\rm b}}$ in place of $q_j$. Under the uniform bound on $1/C_i$ of~\autoref{lem:free-normal-jets} below, the factor $\ell_j^{m+1}$ can be omitted for both sums.
\end{lemma}
The factor $\ell_j$ in the weighted sums accounts for the inverse coefficients at the entrances. It can be omitted if these inverses have a common bound.

\begin{proof}
\noindent{\bf 1.} \emph{The two telescoping sums.}
Write $X=\ehat_l\vb$. Over a complete reflection at $A_i$ we have $X(r_i)-X(l_i)=-(w_{A_i}\cdot X(l_i))w_{A_i}$ up to a rapidly decreasing error by~\autoref{prop:velocity-input}. Pairing with the dual edge $w^A$ of~\autoref{lem:edge-basis} before summation gives
\bse
\be
 \sum_{i\leq j,\ A_i=A}w_A\cdot X(l_i)
 =G(w^A,X(t_0)-X(r_j))+\Obig(1).
\ee
Here the errors include the free flights, direct passages and any omitted initial segment. Their norms are summable. We apply~\eqref{eq:velocity-free-input} only at the two ends. Estimating each term separately by that bound would give a quadratic cost in the bounce count. For $X=\vb'$ the same identity holds if the defects of the linearized velocities are summable, as in~\autoref{cor:free-velocity-derivatives}.

For the second sum we use~\eqref{eq:upper-transfer} at free times. The sum over orders $j\geq1$ at these times is bounded by Step~1 of~\autoref{prop:impulse-gradient}. The algebraic increment $(e^{f_i L_i}-\Id)F(l_i)$ costs at most $C q_i^{\gamma_{\rm b}}\ell_i |w_{A_i}\cdot\vb(l_i,x_*)|$. On a dyadic block of entrances with $t_{\rm d}\leq l_i<2t_{\rm d}$, the count and normal speed bounds of~\autoref{lem:weighted-entrances} give the following estimate for every fixed $m\geq0$
\bel{eq:returns-on-dyadic-block}
 \sum_i q_i^{\gamma_{\rm b}}\ell_i^m |w_{A_i}\cdot\vb(l_i,x_*)|
 \lesssim (\log t_{\rm d})^m t_{\rm d}^{-(2-\gamma_{\rm b})/6}.
\ee
\ese
Thus the algebraic increments are summable. The signed spatial increments telescope up to this bounded error, and the terms for different walls occupy disjoint components. The endpoint bounds on $F$ give the assertion, including~\eqref{eq:velocity-return-cost} when $\gamma_{\rm b}=1$.

\vskip.2cm
\noindent{\bf 2.} \emph{The multipliers.}
Projecting the transfer by $\Pi$ shows that the total variation of $\Pi F$ along free times is bounded by the same summable algebraic increments and errors. At consecutive visits $i<i'$ to $A$ we use
\be
 C_{i'}^{-1}-C_i^{-1}=(C_i-C_{i'})C_i^{-1}C_{i'}^{-1}.
\ee
 Both $1/C_i$ and $1/C_{i'}$ have norm $\Obig(\ell_j)$ for $i'\leq j$. The product estimate therefore bounds the total variation of $C_i^{-m}$ on this subsequence by $C_m\ell_j^{m+1}$. The frame matrices are bounded with bounded total variation. Summation by parts now proves the weighted estimate.
With a uniform bound on the inverses of the wall coefficients the same difference identity gives bounded total variation independently of $\ell_j$.
In particular, for $\gamma_{\rm b}<2$ the same dyadic estimate controls the Gronwall sum in~\autoref{prop:incoming-second} below with $\omega_i=q_i^{\gamma_{\rm b}}\ell_i^4$. At $\gamma_{\rm b}=2$ the power of $t_{\rm d}$ vanishes. The quadratic bound alone therefore gives no uniform Gronwall factor by this argument.
\end{proof}

\paragraph{The remaining second derivatives.} We differentiate the complete transfer, including the terms produced between successive entrances. The projection onto the active coefficients annihilates $\mathcal D_{A_i,l_i}f_i$ at that step. A later algebraic increment can transfer it back to this projection.
\begin{proposition}[Reduction to second derivatives of the active wall coefficients]\label{prop:incoming-second}
Under the hypotheses of~\autoref{lem:impulse-mixed}, put
\bel{eq:signed-incoming}
 Z_{i,d}=(w_{A_i}\cdot\vb(l_i))\,\mathcal D_{A_i,l_i}\big(\ve_d(l_i) C_i\big),\qquad 1\leq d\leq n .
\ee
With $\|\cdot\|$ denoting the norm of $G^\infty_{s,z(t)}(\Mcal_t)$, one has at all free times up to $t$
\bel{eq:projected-free}
 \sup_{v\leq t,\ v\ {\rm free}}\|\ehat F(v)\|
 \leq C(2+t)^M\Bigl(1+\sup_{j:\,r_j\leq t}\Bigl\|\sum_{i\leq j}Z_i\Bigr\|\Bigr).
\ee
Only the complete reflected passages enter the sums, with the empty sum equal to zero. The exponent $M$ can be fixed before $p,p',D_0$ and the constant is uniform in $c$ and the endpoint.
\end{proposition}

\begin{proof}
\noindent{\bf 1.} \emph{The two exterior derivatives.}
We take the exterior derivative in the moving frame and all derivatives inside the norm in the fixed frame. In this recurrence $Y=(\ve_d F)_d$ denotes the derivatives of the scalar entries of $F$. The norms of $Y$ and $\ehat F$ are uniformly equivalent by the bounds on both frame matrices. At entry we set $W=\ve_d(l_i)$ and write each nonzero component of $\mathcal D_{A_i,l_i}$ as $\pm X$, with $J_i=Xf_i$. Differentiating $J_i=-X\big((w_{A_i}\cdot\vb(l_i))/C_i\big)$ gives
\bel{eq:mixed-impulse}
 \begin{aligned}
 WJ_i
 &=\frac{w_{A_i}\cdot\vb(l_i)}{C_i^2}\big(X(W C_i)+[W,X]C_i\big)
   -\Bigl(\frac{2J_i}{C_i}+\frac{w_{A_i}\cdot X\vb(l_i)}{C_i^2}\Bigr)W C_i\\
 &\quad -\frac{w_{A_i}\cdot W(X\vb(l_i))}{C_i}
   +\Bigl(J_i+\frac{w_{A_i}\cdot X\vb(l_i)}{C_i}\Bigr)\frac{w_{A_i}\cdot W\vb(l_i)}{w_{A_i}\cdot\vb(l_i)}.
 \end{aligned}
\ee
In particular the product $(X C_i)(W C_i)$ has disappeared. This identity holds before we take the Gevrey sum, so it includes every distribution of the inner derivatives over the factors of the inverse coefficient.

We use $\eta_i=\ell_i^2|w_{A_i}\cdot\vb(l_i,x_*)|$ and $\omega_i=q_i^{\gamma_{\rm b}}\ell_i^4$ with $\gamma_{\rm b}=1$ for the original bound and $1\leq\gamma_{\rm b}<2$ for the more general bound of~\autoref{lem:impulse-mixed}. By~\eqref{STab-expr} the commutator term is a linear map on $\Pi Y$ of norm $\Obig(q_i^{\gamma_{\rm b}} \eta_i)$. Writing $X=X^b\ehat_b$ and $W=W^a\ehat_a$ with summation over $a,b$, we have
\be
 w_{A_i}\cdot W(X\vb(l_i))=W(X^b)\big(w_{A_i}\cdot\ehat_b\vb(l_i)\big)+W^a X^b\big(w_{A_i}\cdot\ehat_a\ehat_b\vb(l_i)\big) .
\ee
 The first term involves a derivative of a frame entry, hence belongs to the terms acting on $\Pi Y$. The second is bounded by~\eqref{eq:second-free-velocity}. Since $J_i=Xf_i$, the last term of~\eqref{eq:mixed-impulse} is exactly $(X C_i)(w_{A_i}\cdot W\vb(l_i))/C_i^2$. Thus this term acts on the derivatives of the coefficient without division by the normal velocity.

\vskip.2cm
\noindent{\bf 2.} \emph{The projected increments.}
Write $Y_i=Y(l_i)$. At the next entrance (or the final free time) write $\ve_d(l_{i+1})=\sum_e (H_i)_d{}^e\ve_e(l_i)$. This change acts only on the index $d$, with $\|H_i-\Id\|\lesssim \eta_i+(2+l_i)^{-3}$, by the frame part of~\eqref{eq:upper-transfer}. The intervening free and direct errors are $\Obig_{\nu_*}((2+l_i)^{-\nu_*})$ for each fixed $\nu_*>0$ after summation, by the count in~\eqref{eq:weighted-entrances}. Put $\alpha_i=\eta_i+(2+l_i)^{-3}$. Applying $W$ to the algebraic transfer gives $(e^{f_i L_i}-\Id)Y_i$ after subtraction of the incoming derivative, and $(W f_i)L_i e^{f_i L_i} F(l_i)$. In the latter expression the coefficient of $W C_i$ is $\Obig(q_i^{\gamma_{\rm b}} \eta_i)$ and the remaining term has a fixed polynomial bound.

We include the free evolution up to the next entrance and combine this calculation with~\eqref{eq:mixed-impulse} and~\eqref{eq:second-free-defects} to obtain
\bse
\bel{eq:mixed-recurrence}
 Y_{i+1}-Y_i=B_iY_i+N_i\Pi Y_i+M_i\Pi Y_i+H_i Z_i/C_i^2+E_i ,
\ee
where $\Pi$ acts separately for each $d$. For a fixed $m$ the bounds are
\be
 \|B_i\|\lesssim\alpha_i,\quad
 \|N_i\|\lesssim q_i^{\gamma_{\rm b}}\alpha_i,\quad
 \|E_i\|\lesssim(2+t)^m,\quad
 \Pi M_i=\Pi Z_i=0,\quad
 \Bigl\|\sum_{i\leq j}M_i\Bigr\|\lesssim \omega_j .
\ee
\ese
 Indeed $M_i$ consists precisely of the coefficients of $W C_i$, $X C_i$ and $W(X^b)$ in the last three terms of~\eqref{eq:mixed-impulse}, with the signs of the respective components and the factor $H_i$. The partial sum bound follows from~\autoref{lem:impulse-mixed} since $H_i$ has bounded total variation by $\sum_i\alpha_i<\infty$. The matrix $H_i$ commutes with $\Pi$. The discarded terms, the direct passages and the intervening Kasner epochs contribute bounded errors by Step~1 of~\autoref{prop:impulse-gradient}. We can stop the last increment at any free time. The fixed initial interval is covered by~\eqref{eq:finite-radius}.

\vskip.2cm
\noindent{\bf 3.} \emph{Summation before estimating the norm.}
The terms $\mathcal D_{A_i,l_i}f_i$ at different walls act on disjoint sets of components. Summation by parts separately on the visits to each wall, with the variation bound of Step~2 of~\autoref{lem:impulse-mixed}, gives
\be
 \Bigl\|\sum_{i\leq j}H_i Z_i/C_i^2\Bigr\|
 \lesssim \ell_j^3\max_{h\leq j}\Bigl\|\sum_{i\leq h}Z_i\Bigr\| .
\ee
We set $h_i=\max(\|\Pi Y_i\|,\|Y_i\|/\omega_i)$. Projecting~\eqref{eq:mixed-recurrence} first removes both signed terms. A second summation by parts therefore gives
\bse
\be
 \|\Pi(Y_{i+1}-Y_i)\|\lesssim \omega_i\alpha_i h_i+\|E_i\| ,
\ee
\be
 \omega_j^{-1}\Bigl\|\sum_{i<j} M_i\Pi Y_i\Bigr\|
 \lesssim \|\Pi Y_1\|+\sum_{i<j}\|\Pi(Y_{i+1}-Y_i)\| .
\ee
\ese
Summing the full recurrence and using monotonicity of $\omega_i$ yields
\be
 h_j\lesssim \|Y_1\|+\sum_{i<j}\big(\|E_i\|+\omega_i\alpha_i h_i\big)
       +\ell_j^3\max_{h<j}\Bigl\|\sum_{i\leq h}Z_i\Bigr\| .
\ee
 Applying~\eqref{eq:returns-on-dyadic-block} with $m=6$ and summing the dyadic blocks gives a convergent series since $(2-\gamma_{\rm b})/6>0$. The term $(2+l_i)^{-3}$ is summable with the same weight by~\eqref{eq:weighted-entrances}. Thus $\sum_i \omega_i\alpha_i$ is bounded independently of $t$. The discrete Gronwall inequality proves~\eqref{eq:projected-free} since the count and $\omega_j$ have fixed polynomial bounds.
\end{proof}

\paragraph{The gain before a derivative reaches an active coefficient.}
After the projection in~\autoref{prop:incoming-second}, we count how many algebraic transfers are needed for a spatial derivative to reach an active coefficient. We do this at the original radius, allowing the derivatives to fall on different factors. In~\eqref{eq:velocity-shifts} the bootstrap growth exponents $p$ and $p'$ control, respectively, the sums with $\nu=0,1$ and the estimates with $\nu=2,3$ and fixed derivative orders. The level $h$ of a component is the sum of the coefficients of its form~\eqref{eq:slot-weights} in the wall basis.

We fix $p$ before $D_0$, whereas $p'$ may depend on $D_0$. We denote by $\gamma_1$ and $\gamma_2$ the growth exponents for the first and second spatial derivatives of the incoming wall coefficients, and by $\delta$ the exponent of the gain per algebraic transfer. For the components of shear and torsion at level $h$, we use the exponent $\gamma_\nu+(h-1)\delta$ at derivative order $\nu=1,2$. Wall coefficients are at level $1$, while the spatial derivative terms enter at levels $h\geq n-2$. Compatibility with the bootstrap bounds of~\eqref{eq:velocity-shifts} therefore requires $\gamma_1+(n-3)\delta\geq p$ and $\gamma_2+(n-3)\delta\geq p'$. The decay available when summing the algebraic transfers allows us to choose $\delta<1/3$. We choose $\gamma_1>1/2$ to control the contribution of the derivatives of the incoming normal velocity, and $\gamma_2\geq2\gamma_1$ to account for products of first derivatives.

\begin{proposition}[Gain from successive algebraic transfers]\label{lem:algebraic-gain}
Under the hypotheses of~\autoref{prop:incoming-second}, choose $0<\delta<1/3$ and exponents $\gamma_1,\gamma_2$ satisfying
\bel{eq:algebraic-exponents}
 \gamma_1>1/2,\qquad \gamma_2\geq2\gamma_1,\qquad
 \gamma_1+(n-3)\delta\geq p,\qquad
 \gamma_2+(n-3)\delta\geq p' .
\ee
At all entrances, including the last one if the solution has yet to reach the exit, one has
\bel{eq:algebraic-gain}
 \|\ehat^\nu C_{A_i}(l_i)\|_{G^\infty_{s,z(t)}(\Mcal_t)}
 \leq C(2+l_i)^{\gamma_\nu},\qquad \nu=1,2 .
\ee
In particular the supremum of the partial sums of $Z_i$ in~\eqref{eq:projected-free} is bounded by $C(2+t)^{\gamma_2-1/3}$. The constants are independent of $c$ and the endpoint.
\end{proposition}

\begin{proof}
\bse
\noindent{\bf 1.} \emph{The normal components.}
We restrict all fields to the spatial ball $\Mcal_t$ and take their Gevrey norms at $R=z(t)$. On a block of complete reflections with $t_{\rm d}\leq l_i<2t_{\rm d}$ the count is $\Obig(t_{\rm d}^{1/6})$ by~\eqref{eq:weighted-entrances}. We claim that
\bel{eq:dyadic-normal}
 \sum_i\|w_{A_i}\cdot\ehat\vb(l_i)\|\lesssim t_{\rm d}^{1/6}(\log t_{\rm d}).
\ee
Indeed at order zero we use the transverse bound~\eqref{eq:rolling-transverse-velocity} with the input~\eqref{eq:velocity-free-input}. Writing $d_i=G(-V,\vb(l_i,x_*))$, the splitting~\eqref{eq:rolling-velocity-split} bounds each summand at order zero by
\be
 C\Bigl(1+q_i\frac{|w_{A_i}\cdot\vb(l_i,x_*)|}{d_i}\Bigr).
\ee
We used $d_i\gtrsim t_{\rm d}^{-1}$ and the rapidly decreasing spatial oscillation of $\vb$. The reflection formula and squeezing give
\be
 (w_{A_i}\cdot V)|w_{A_i}\cdot\vb(l_i,x_*)|
 \leq d_i-G(-V,\vb(r_i,x_*))+\Obig_{\nu_*}(t_{\rm d}^{-\nu_*})
\ee
\ese
for every fixed $\nu_*>0$. We divide by $d_i$ and sum, using $1-x\leq-\log x$ for $0<x\leq1$ and the monotonicity of $G(-V,\vb)$. The logarithmic differences telescope across the disjoint passages up to an upper bound $C(\log t_{\rm d})$ by~\eqref{eq:finite-passage} and compression. Since $\min_A w_A\cdot V>0$, this proves the order-zero estimate. The sum over orders $j\geq1$ contributes at most $CR t_{\rm d}^{2/3}$ per entrance by~\eqref{eq:second-free-velocity}, proving~\eqref{eq:dyadic-normal}.

\vskip.2cm
\noindent{\bf 2.} \emph{The levels of the components.}
For a shear or torsion component with form~\eqref{eq:slot-weights} let $h$ be the sum of the coefficients of that form in the wall basis. The wall coefficients have $h=1$. Each action of $L_i$ lowers $h$ by one, and~\eqref{eq:derivative-walls} places each nonzero component of $\mathcal D_{A_i,l_i}I_i$ at $h\geq n-2$. In particular, if $F_h$ denotes the components at level $h<n-2$, then
\bel{eq:lower-transfer}
 F_h(r_i)-F_h(l_i)
 =\sum_{k\geq1}\frac{f_i^k}{k!}\big(L_i^k F_{h+k}(l_i)\big)_h
   +\mathcal R_{i,h}.
\ee
The sum is finite. At every time $v$ within the bounce, $L_i\mathcal D_{A_i,v}=0$ by the restrictions on the component indices in the proof of~\autoref{prop:impulse-gradient}. Thus variation of constants in these levels involves only the algebraic exponential and the discarded sources. Replacing the complete integral by $f_i$ uses~\eqref{eq:second-free-defects}. The errors, including the intervening Kasner and direct contributions, are rapidly decreasing through two derivatives. At the second derivative we use the proof of~\eqref{eq:second-free-defects}. Differentiating the discarded equations costs at most one fourth derivative, giving $C_{\nu_*} c^{-1}t_{\rm d}^{-2\nu_*}$, and the term of order zero costs $C_{\nu_*}t_{\rm d}^{-2\nu_*}$. For the sum over $j\geq1$ we can instead use~\eqref{eq:lower-transfer} as a difference of endpoint expressions with no derivative in their definition. Three derivatives then cost a polynomial by~\eqref{eq:velocity-shifts} and~\eqref{eq:velocity-full-tail}. Taking the geometric mean as in that proof gives the uniform estimate.

\vskip.2cm
\noindent{\bf 3.} \emph{Summing the increments.}
For $\nu=1$ and then $\nu=2$, divide the norms of $\ehat^\nu F_h$ at time $v$ by $(2+v)^{\gamma_\nu+(h-1)\delta}$ for $1\leq h<n-2$. Denote their maximum over the selected free times reached up to the end of the block by $D_\nu$, enlarged to at least one. At $h\geq n-2$ the same normalized bound follows directly from~\eqref{eq:velocity-shifts},~\eqref{eq:velocity-full-tail} and~\eqref{eq:algebraic-exponents}. For $\nu=2$ we use the bound for $D_1$ already obtained.

We give the summation details. Write $L=\log t_{\rm d}$ and use a fixed power $L^m$, which may increase from line to line. From the quotient $f_i$, the bound $\|C_i^{-1}\|\lesssim L$ and Step~1 we obtain
\bse
\be
 \max_i\|f_i\|\lesssim Lt_{\rm d}^{-1/2},\qquad
 \sum_i t_{\rm d}^{-\gamma_1}\|\ehat f_i\|
 \lesssim L^m t_{\rm d}^{-1/3} D_1 ,
\ee
\be
 \sum_i t_{\rm d}^{-\gamma_2}\|\ehat\ehat f_i\|
 \lesssim L^m\big(t_{\rm d}^{5/6-\gamma_2}+t_{\rm d}^{-1/3}D_2\big).
\ee
\ese
Indeed the normal speed bound is Step~3 of~\autoref{lem:weighted-entrances}, with the terms of order at least one estimated as in Step~2 of~\autoref{prop:impulse-gradient}. Two derivatives on the numerator cost $t_{\rm d}^{1/6+2/3}$ after summation. A derivative on each factor costs $CL^m t_{\rm d}^{1/6+\gamma_1}$, and two on $1/C_i$ cost $CL^m t_{\rm d}^{-1/3}(t_{\rm d}^{2\gamma_1}+t_{\rm d}^{\gamma_2}D_2)$. These yield the second inequality. The sum of $t_{\rm d}^{-\gamma_2}\|\ehat f_i\|^2$ is at most $CL^m t_{\rm d}^{-2/3}$ by the first inequality once $D_1$ is bounded.

In~\eqref{eq:lower-transfer}, if all $\nu$ derivatives hit $F_{h+k}$, the sum of normalized increments costs at most $CL^m t_{\rm d}^{-k(1/3-\delta)}D_\nu$. Here we used $\sum_i\|f_i\|^k\leq CL^m t_{\rm d}^{-k/3}$. For $\nu=2$, putting one derivative on $f_i^k$ and one on $F_{h+k}$ gives the same bound since $\gamma_2\geq2\gamma_1$ and $D_1$ is bounded. If all derivatives hit $f_i^k$, the remaining factor costs at most $Ct_{\rm d}^{1/6}$ by~\eqref{std-rolling-zero}. The preceding sums give at most $CL^m(t_{\rm d}^{-1/6}+t_{\rm d}^{1-\gamma_2})D_\nu$, omitting the second term for $\nu=1$. Every power is strictly negative. Consequently each block adds at most $Ct_{\rm d}^{-\epsilon_0}D_\nu$ to the preceding maximum, for some $\epsilon_0>0$. Absorbing this term at late times and multiplying the resulting factors over the dyadic blocks gives a uniform bound. The initial interval is covered by~\eqref{eq:finite-radius}. This proves~\eqref{eq:algebraic-gain} since only the preceding complete passages enter an incoming value.

The frame equations contain no term in $\mathcal D_{A_i,l_i}I_i$. Differentiating their algebraic transfers gives a summable coefficient $C\|f_i\|$ on the old derivative in the increment, with input $C\|\ehat f_i\|$ and rapidly decreasing errors. The frame derivatives at entry are therefore $\Obig(t_{\rm d}^{\gamma_1})$. Expanding~\eqref{eq:signed-incoming} and using $\gamma_2\geq2\gamma_1$ gives
\be
 \sum_{t_{\rm d}\leq l_i<2t_{\rm d}}\|Z_i\|\lesssim t_{\rm d}^{\gamma_2-1/3}.
\ee
Summation over the blocks proves the last assertion.
\end{proof}

\paragraph{Projection onto an active coefficient.}
Let $3\leq n\leq9$. For an entrance $j$ write $\pi_j$ for projection onto $C_{A_j}$. For an earlier complete reflection $i$ let
\bel{eq:intervening-ordered}
 \mathcal P_{ji}=e^{I_{j-1}L_{j-1}}\cdots e^{I_{i+1}L_{i+1}},\qquad I_k=I_k(r_k),
\ee
with only intervening complete reflections in this ordered product. These are the algebraic maps on shear and torsion in~\eqref{eq:upper-transfer}.

\begin{lemma}[Projection of the spatial derivative terms onto a later active coefficient]\label{lem:projection-degree}
On the components of the spatial derivative term~\eqref{eq:spatial-impulse-operator} associated with the field $\ve_l$, the polynomial $\pi_j\mathcal P_{ji}$ is either zero or homogeneous of degree $n-3+n-l$ in the intervening integrals $I_k$. In the latter case the list from $A_i$ through $A_j$ contains every wall $1,\ldots,n-1$. These assertions hold also for an insertion obtained by differentiating this term in space or varying it at fixed times. Moreover, in any of the Gevrey algebras the corresponding operator norm is bounded by $C(\sum_{i<k<j}\|I_k\|)^{n-3+n-l}$.
\end{lemma}

\begin{proof}
The form of the input is $\xi-\epsilon_l-w_{A_i}$ by~\eqref{eq:derivative-walls}. To reach $w_{A_j}$, the intermediate actions of $L_k$ must subtract exactly
\be
 \sum_{m=1}^{n-1}w_m+\sum_{m=l+1}^n w_m-w_{A_i}-w_{A_j}.
\ee
Each action subtracts one copy of its wall by~\eqref{eq:lower-transfer}. A negative multiplicity or a missing required wall gives zero. Otherwise the sum of the multiplicities gives the degree. Differentiating the inserted scalar or the coefficients of the field does not change the components on which it acts. The factorials of the exponential series give the multinomial estimate at this fixed degree.
{The degree $n-3$ is attained algebraically. The derivative along $\ve_n$ at wall $1$ enters $\vS_1{}^{n-1}$. In the order $m=2,\ldots,n-2$, the shear equation transfers $\vS_{m-1}{}^{n-1}$ to $\vS_m{}^{n-1}$ with coefficient one in $L_m$. The last component is $2C_{n-1}$. This gives a nonzero coefficient of the product of the $n-3$ intervening integrals. In particular there is one such factor for $n=4$, and the product is empty for $n=3$.}
\end{proof}

\bei
\item For $4\leq n\leq9$ the minimum degree $n-3$ is positive. {The intervening integrals and the time between passages give the summable bound~\eqref{eq:auxiliary-projection} used in~\autoref{thm:cusp-closure} below.}
\item For $n=3$ the degree can vanish when $l=3$, {as seen in the terms $-\ve_3 I$ in the first two rows of~\eqref{eq:three-transfer-table} below. The projection in~\eqref{eq:three-transfer-projection} removes precisely the two output components that receive these terms.}
\eei

{
\paragraph{The incoming logarithmic derivative in dimension $3$.}
At a free entrance the preceding estimates can be used before propagating the newly active coefficient. A comparison directly in the logarithm avoids a factor $\ell_i$ from taking the inverse of the smallest allowed coefficient.

\begin{corollary}[Logarithmic derivatives on an entrance ball from derivatives at its center]\label{cor:log-center-test}
Take the logarithmic ridge thickness and the provisional estimates of~\autoref{prop:three-first-only} below through the free entrance $l_i$. The first derivative estimate for the active shear or torsion component is needed only on earlier bounces. Write $\widetilde t_i=2+l_i$, $y_i=\va_{\rm tot}^{\text{unit}}(l_i,x_*)$, $\ell_i=\log l_i$, $C_i=C_{A_i}(l_i)$ and $z_i=z(l_i)$. For any fixed $N>0$ take $J_i^*=\lceil C_N(1+y_i)\ell_i\rceil$ with $C_N$ sufficiently large. Set
\bse
\bel{eq:log-center-sum}
 \Lambda_{i,*}=\max_l\sum_{k=0}^{J_i^*}\frac{z_i^k}{(k!)^s}
       \Big(\sum_{|I|=k}|\ehat_I\ehat_l\log|C_i|(x_*)|^2\Big)^{1/2},
\ee
using the component convention of~\eqref{eq:rolling-pointwise-sum}. If $z_i\Lambda_{i,*}=o_L(1)$ uniformly, the quantity of~\eqref{eq:three-entry-log-first} satisfies
\bel{eq:log-center-comparison}
 \Lambda_{i,*}\leq\Lambda_{i,1}\leq
 \big(1+\Obig(z_i\Lambda_{i,*})\big) \Lambda_{i,*}+\Obig_N(\widetilde t_i^{-N}).
\ee
\ese
Consequently one may replace $\Lambda_{i,1}$ in~\eqref{eq:three-weighted-first-only} by $\Lambda_{i,*}$ without changing the criterion, including the last observed entrance.
\end{corollary}
\phantomsection\label{rates:use:14743}

\begin{proof}
\noindent{\bf 1.} \emph{The orders above $J_i^*$.}
At the entrance use~\autoref{lem:last-window} only for $U$ up to $l_i$. In its proof the polynomial bounds on the shifted sums follow from the unshifted and second-line bounds of~\eqref{eq:velocity-shifts} and~\eqref{eq:velocity-full-tail}. The small positive sums of the active coefficient in Step~{\bf 2} concern only the earlier passages. Up to $J(l_i)$ the proof retains an exponential gain of at least $\exp(c'k/(1+y_i))$ at order $k$, and beyond that order the gain stays at its terminal value. For $c^{-1}$ bounded by a fixed power of $\widetilde t_i$ this absorbs the polynomial cost of one shift above $J_i^*$ by choosing $C_N$ large enough. For smaller $c$ apply Step~{\bf 4} there first, choosing the separating power for the requested accuracy. Thus the tail of $\ehat C_i$ costs $\Obig_N(\widetilde t_i^{-N-2})$. On orders $k\leq J_i^*$ replacement by the value at $x_*$ costs at most $Cr(l_i)\widetilde t_i^{p'}$ by one more derivative. Here $J_i^*+2<K_i=\Kmax(l_i)$ at late starts by the logarithmic position bound, and~\eqref{eq:prescribed-spatial-radius} absorbs every fixed polynomial.

\vskip.2cm
\noindent{\bf 2.} \emph{Cancellation of the value at the center.}
Put $C_*=C_i(x_*)$. At the center the positive orders of $\log|C_i|$ through $J_i^*+1$ sum to at most $\sqrt{3}\,z_i\Lambda_{i,*}$ by separating the last index. The ordered product rule applied to the exponential and then to $\ehat C_i=C_i\ehat\log|C_i|$ gives, using Step~{\bf 1},
\be
 \|\ehat C_i\|_{G^\infty_{s,z_i|K_i-2}}
 \leq |C_*|e^{\sqrt{3}\,z_i \Lambda_{i,*}}\Lambda_{i,*}+\Obig_N(\widetilde t_i^{-N-2}).
\ee
The oscillation of $C_i$ is rapidly decreasing. Its positive orders through $K_i-1$ cost at most $\sqrt{3}\,z_i$ times the last bound. Since $|C_*|^{-1}\lesssim\ell_i$, the geometric series for $C_*/C_i$ about $1$ now gives~\eqref{eq:log-center-comparison} after multiplication by $\ehat C_i/C_*$. The inverse thus has norm $\Obig(\ell_i)$ and the shifted bound with exponent $p^\prime$ gives a polynomial bound for $\Lambda_{i,*}$. Hence the oscillation term times $\Lambda_{i,*}$ is still rapidly decreasing. The lower bound follows by restriction to $x_*$. No logarithm beyond the tested orders entered the tail estimate.

\vskip.2cm
\noindent{\bf 3.} \emph{Summation.}
If the sum with $\Lambda_{i,*}$ is $o_L(1)$, each summand and~\eqref{eq:three-log-speed} give $\Lambda_{i,*}\lesssim\widetilde t_i\ell_i^{3\beta-2}$ since $\mathfrak b_i\gtrsim U_i$. Thus $z_i\Lambda_{i,*}=o_L(1)$. The additive remainders are summable with total $o_L(1)$ by~\autoref{cor:logarithmic-bounce-count} and the velocity bound. The reverse implication follows from the lower bound. This reduces the spatial test to the center, leaving the sum over successive entrances to be estimated.
\end{proof}
}

{
\paragraph{The incoming speed in the displacement estimate.}
A derivative of $\log|C_j|$ enters the position at a later encounter $i$ through a transported wall normal. In the derivative of the wall integral this normal is paired with $w_{A_i}$ and multiplied by the incoming speed at $i$. We estimate these factors together.

\begin{lemma}[Transport of a wall normal at the incoming speed]\label{lem:transport-normal-speed}
Let $n=3$. Use the logarithmic ridge bound, radial comparisons, free flight and single-wall estimates of~\autoref{lem:three-speed-tail} below, including~\eqref{eq:three-log-speed}. Write $U_j=\|w_{A_j}\cdot\vb(l_j)\|_{L^\infty(\Mcal_{l_j})}$ and $\widetilde t_j=2+l_j$. For every pair of reached entrances $j<i$,
\bse
\bel{eq:transport-normal-speed}
 U_i\,\bigl|G\bigl(w_{A_i},P(l_i,r_j)w_{A_j}\bigr)\bigr|\lesssim U_i+U_j .
\ee
If $A_j,A_{j+1}$ are $1,2$ in either order, then
\bel{eq:transport-speeds-pair}
 \sup_{j<k\leq i}U_k\lesssim U_j .
\ee
\ese
The constants are independent of the number of reflections. No exit at $i$ is required.
\end{lemma}
\phantomsection\label{rates:use:14781}
\begin{proof}
\noindent{\bf 1.} \emph{The two pairings.}
Work at $x_*$. Put $N(v)=P(v,r_j)w_{A_j}$ at free endpoints $v\geq r_j$. By~\eqref{eq:rolling-whole-transport}, as in~\eqref{eq:wall-pair-transport}, we have $|N(v)|_{p(v)}\lesssim\sqrt{(2+v)/\widetilde t_j}$, where $p=\va/\rho$. Conversion to the Euclidean norm costs at most a power of $\log v$ by~\eqref{eq:geometric-ridge-bounds}. The reflection preserves the pairing if both vectors are reflected. Thus
\bse
\bel{eq:transport-pair-velocity}
 G(N(l_i),\vb(l_i))=-u_j(x_*)+O_M(\widetilde t_j^{-M})\qquad(M>0).
\ee
Indeed each velocity defect is paired with $N$ at the endpoint of that defect. The endpoint bound~\eqref{eq:finite-passage} costs only a polynomial in the starting time, absorbed by rapid decay before summing by~\autoref{cor:logarithmic-bounce-count}.

For the position, start with $|G(w_{A_j},\va(r_j))|\lesssim\hsub(r_j)$ and use~\autoref{prop:linear-accumulated-positions} from $r_j$ to $l_i$. Here $(r_j-l_j)U_j\lesssim (2+r_j)^{1/6}+\ell_j$ by the endpoint displacement estimate, with $\ell_j=\log l_j$, using~\eqref{eq:finite-passage} in the logarithmic terms. Thus $r_j-l_j=o(\widetilde t_j)$ by~\eqref{eq:three-log-speed}. Each intervening displacement in~\autoref{prop:single-wall-endpoints} has size $O(\ell_h)$ since $|C_h|$ and $\mu(l_h)$ have polynomial upper and inverse bounds. Pair it at $r_h$ with $N(r_h)$. By~\eqref{eq:transport-pair-velocity}, the velocity errors integrated once more cost $O_M(\widetilde t_i\widetilde t_j^{-M})$. Hence for some fixed $m$
\bel{eq:transport-pair-position}
 |G(N(l_i),\va(l_i))|
 \lesssim \hsub(r_j)+\widetilde t_i U_j+
       \sqrt{\widetilde t_i/\widetilde t_j}\,\ell_i^m
 \lesssim \widetilde t_i U_j .
\ee
\ese
The last inequality uses~\eqref{eq:common-switching} and~\eqref{eq:three-log-speed}. Since $G(N,N)=2$, the square of $|N(l_i)|_{p(l_i)}$ is $2+2G(N(l_i),\va(l_i))^2/\rho(l_i)^2$. The new normal has bounded norm at $p(l_i)$ by the entrance height. In this frame $|\vb|_{p(l_i)}\lesssim Y/\rho(l_i)\lesssim\widetilde t_i^{-1/2}$ by the causal bound (with the rapidly decreasing constraint errors), so the upper bound on the normal speed is uniform on the ball by spatial fluctuation. Cauchy--Schwarz and this upper bound give~\eqref{eq:transport-normal-speed}.

\vskip.2cm
\noindent{\bf 2.} \emph{After an alternation.}
Through successive visits to $1,2$, the sum $\vb^1+\vb^2$ is constant to rapidly decreasing accuracy. Denote its initial value at $l_j$ by $\zeta$. It is nonnegative up to the constraint error. At each change between these two walls the incoming speed decreases by $\zeta$ to the same accuracy, as in Step~{\bf 1} of~\autoref{prop:three-count-growth} below. The first pair gives $\zeta\lesssim U_j$, and all later speeds in this alternation are $O(U_j)$. Here and below the accumulated errors, including the spatial oscillations, are negligible by~\eqref{eq:three-log-speed}. At the last such reflection before a visit to wall $3$, both $\vb^1,\vb^2$ are therefore $O(U_j)$ on exit. At entry to wall $3$ they retain this bound and $\vb^3-\vb^2<0$. Thus $\vbtot\lesssim U_j$ there. The decrease of $-G(\barrew,\vb)$ and its comparability with $\vbtot$ in~\autoref{lem:three-speed-tail} below give~\eqref{eq:transport-speeds-pair} for every later entrance.
\end{proof}

}
\section{Conditional nonlinear continuation and linearized stability}
\label{sec:closure-common}

\subsection{Simultaneous improvement of the pointwise and energy bounds}
\label{subsec:normalized-estimates}
\label{subsec:common-bootstrap}

\paragraph{Pointwise contributions.}
We combine the energy estimates of~\autoref{sec:linear-higher-order-estimates} with the pointwise estimates of~\autoref{sec:successive-wall-encounters}. Between consecutive comparison times we must improve both bounds at the current cutoff. At an exit where $\Kmax$ increases, the energy just before the exit must also control the additional spatial derivatives. Using~\autoref{prop:coupled-improvement} below and the test at each jump, we prove the conditional continuation and stability results of Theorems~\ref{thm:rolling-existence-conditional} and~\ref{thm:rolling-linear-stability}.

We verify these criteria for $4\leq n\leq9$ under the hypotheses of~\autoref{thm:cusp-closure} below in~\autoref{sec:closure-higher}. The argument for $n=3$ begins in~\autoref{sec:three-bootstrap}.

{Fix $1<s<2$, the cutoff~\eqref{eq:maximum-pointwise-order} and the amplitudes in~\eqref{std-rolling-high} and~\eqref{std-rolling-en}, with a common pointwise constant $C\geq1$. We use nonincreasing radii bounded away from zero on compact time intervals, with $R_2$ as in~\eqref{R2-val}. The choice $R_\infty=R_0/(C(2+t)^\lambda\hder(t))$, $\lambda\geq0$, is sufficient for the comparison with $\Lambda$ when~\eqref{eq:rolling-derivative-factor} holds. For the polynomial radii of~\autoref{thm:cusp-closure} below we check the product $R_\infty\Lambda$ directly. At changes of cutoff we use the corresponding one-sided values of both radii. All constants are independent of final time and energy truncation.}

Let $P,E$ be the suprema over times and components of the pointwise norms and the square root of the energy, respectively, divided by their bounds~\eqref{std-rolling-high} and~\eqref{std-rolling-en}. Retain the Sobolev shift and test the frame separately. For variations normalized by initial size use~\autoref{thm:rolling-linear-stability}. In~\eqref{eq:common-rows}, $P_*$ and $E_*$ denote the respective contributions independent of $P$ and $E$.

Include the low orders for squeezing, both frame bounds and~\eqref{std-rolling-zero}. For $n=3$ the first line may be replaced by~\eqref{eq:three-zero-target}, as studied in~\autoref{subsec:three-quadratic}. Require all targets initially and allow twice their values in the bootstrap. At order zero distinguish free times from bounce interiors. At a turn use the current phase in~\autoref{sec:pointwise-estimates}. Any enlargement must still control the low orders required by the energy and finite endpoint criterion.

For the solution,~\autoref{prop:velocity-input} bounds $\mathcal A_{\rm cut}(\ehat\vb)$ at $2R_2(t)$ under the passage hypotheses stated there. At $R=R_\infty(t)$ it gives the same bound under the shifted estimates~\eqref{eq:velocity-shifts}. In general we evaluate~\eqref{eq:admitted-input} by restricting all earlier fields to the spatial ball $\Mcal_t$ and using the Gevrey radius $R=R_\infty(t)$, keeping the contribution~\eqref{eq:admission-cost} of the spatial derivatives added at the exit. If $R\Lambda \mathcal A_{\rm cut}(\ehat\vb)\leq D$ on the bootstrap interval,~\eqref{eq:admitted-velocity} gives at every free time
\bel{eq:admitted-output}
 \frac{\|\vb(v_j)\|_{\dot{G}^\infty_{s,R|K_j+1}}}{1+q_j}\leq C_{n,s,D}R \mathcal A_{\rm cut}(\ehat\vb),\qquad
 \frac{\|\vb'(v_j)\|_{G^\infty_{s,R|K_j}}}{1+q_j}\leq C_{n,s,D}\mathcal A_{\rm cut}(\vb').
\ee
Indeed, the sum in~\eqref{eq:admitted-velocity} is bounded by the convergent series with argument $CD$. For the first estimate we split off the last index in each nonempty multi-index. Its weight costs at most $R$, and summing over that index costs at most $\sqrt n$.

For the positions we apply~\autoref{lem:admitted-integral} with $\del_t\va=\vb$ or use~\autoref{prop:joined} with the bound on the full product in~\autoref{lem:euclidean-reflection-products} when its hypotheses hold. For $\vS,\vT,P-\Id,P^{-1}-\Id$ we use~\eqref{eq:admitted-integral} with the localized expressions of~\autoref{subsec:linearized-integrated-STe} and the local bounds on a final partial interval. For each missing order we keep the coefficient in~\eqref{eq:missing-orders}, including its dependence on the radius of the ball. We first apply~\eqref{eq:inverse-all-orders} when the energy entry carries a weight. Dividing by the target amplitude gives the contributions of the initial values, the pointwise bounds and the energy to the first inequality below.

\paragraph{The nonlinear energy bound.}
We first estimate the term independent of the Gevrey radius. Summing the ridge inequalities~\eqref{eq:rolling-geometry} over pairs of distinct walls among the first $n-1$, we obtain
\bse
\be
 \vatot-\va^n=\sum_{A<n}w_A\cdot\va\geq(n-1)\fsub(\vatot)\geq(n-1)\hsub(t).
\ee
By~\eqref{wA-concrete-walls}, $\va^1\leq\cdots\leq\va^n$ and $\va^{n-2}\geq0$, since otherwise $w_1\cdot\va<0$. The same wall gives $\vatot-\va^n+\va^1\geq\va^{n-1}$. Thus, even for $i=j$ in the frame term, we have
\be
 \va^i+\va^j-\va^k-\vatot\leq 2\va^n-\va^1-\vatot\leq\va^n-\va^{n-1}\leq\va^n .
\ee
\ese
The shear weights are at most one since $i<j$, and so are the weights on the gradients of the exponents. The bounds through order one, the frame bounds and the bounded volume therefore give
\bse
\be
 \mathscr N_{\emptyset}(t;U)\leq C_0(2+t)^\ell e^{a_*(t)-(n-1)\hsub(t)} .
\ee
With $C_0,\ell$ fixed by the low orders independently of the cutoff and of the final radius normalization, we can choose $\Cen$ once, together with~\eqref{eq:five-choice}, so that
\be
 \Cen>1+\sup_{u\geq t_0}
 \frac{\big(\log(C_0/\eps)+\ell\log(2+u)-(n-1)\hsub(u)\big)_+}{\hcomp(u)} .
\ee
\ese
The numerator vanishes at late times and $\inf_{u\geq t_0}\hcomp(u)>0$. Since $a_*\geq\hcomp$, this gives a uniform strict margin below $\eps e^{\Cen a_*}$ before we fix~\eqref{eq:maximum-pointwise-order}. For an already prescribed $\Cen>1$ the estimate leaves only a compact initial interval to check.

Under~\autoref{prop:five-energy}, fix $t_*$ and $c_*$ as in its proof and write $R_{2,*}=c_*(2+t)^{-D_0}/2$. Decreasing $c_*$ once, we arrange $R_{2,*}\leq R_c$ up to $t_*$. Step~2 of that proof and~\eqref{eq:five-energy} give a uniform bound $B$ for the square root of the energy at $R_{2,*}$ divided by $\eps e^{\Cen a_*(t)}$. Indeed on the later interval the quotient is bounded by $C\eps^{-1}(2+t)^m e^{-(\Cen-2)a_*(t)}$, with $\Cen>2$ by~\eqref{eq:five-choice}. We may decrease $R_{2,*}$ by a constant factor in~\eqref{R2-val} without changing its logarithmic derivative. At $R_2=(c/c_*)R_{2,*}$ with $0<c\leq c_*$, separating order zero in~\eqref{eq:rolling-Gevrey-energy} gives
\be
 \frac{\mathcal E_{s,R_2|N}(t;U)}{\eps^2 e^{2\Cen a_*(t)}}
 \leq \frac{\mathscr N_{\emptyset}(t;U)^2}{\eps^2 e^{2\Cen a_*(t)}}
       +\Big(\frac{c}{c_*}\Big)^2 B^2 .
\ee
Once the first term has a uniform strict margin below one, a single choice of $c$ gives the energy inequality of~\eqref{eq:common-rows} with $\beta_2=\delta=0$ and $E_*<1$. At this final radius the pointwise test in~\eqref{eq:common-determinant} reduces to $\alpha<1$ and $P_*+\beta_1 E_*\leq1-\alpha$. Under the upper-radius tests~\eqref{eq:velocity-shifts}, the estimates~\eqref{eq:velocity-full-tail}--\eqref{eq:velocity-free-input} are independent of this last reduction of $R_2$. In particular the velocity estimate at a free time contributes no term to $\beta_1 E$. This conclusion concerns that contribution alone. We do not add $C_{\rm lin}$ to $C_{\rm tr}$, since these coefficients refer to different systems. For an alternative estimate we can use the time derivative of the solution in the linearized system, as in~\autoref{lem:time-recovery}.

\paragraph{Sources in the linearized energy estimate.}
When applying~\autoref{prop:independent-growth} to a variation, we use the radius and cutoff prescribed there. In this argument we include in $E$ the supremum of $\varepsilon_N(t)/M_E(t)$ over the bootstrap interval, with $M_E$ the target energy amplitude. This also accounts for the undifferentiated exponent and frame variations in~\eqref{eq:linear-energy-STabLe-estimate}. We divide~\eqref{eq:independent-growth} by $M_E(t)$. On a late interval the factor $G(t)=Ce^{C_{\rm g}a_*(t)}$ multiplies the initial energy and the commutator from the change to symmetric variables at $\underline t$. The commutator from the reverse change at $\overline t$ enters without this factor. If
\be
 \|S(v)\|_{G^2_{s,R_2|N}}+\|\mathfrak C^{>K}(v)\|_{s,R_2|N}
 \leq \eta_0(v)+\eta_1(v)P+\eta_2(v)E ,
\ee
the three integral contributions to $E_*,\beta_2,\delta$ are respectively bounded by
\be
 \sup_t\frac{G(t)}{M_E(t)}\int_{\underline t}^t \eta_i(v)\,dv,\qquad i=0,1,2 .
\ee
For the endpoint terms we apply the same decomposition in $1,P,E$ to
\be
 \frac{G(t)}{M_E(t)}\|\mathfrak C_{\rm in}^{>K}(\underline t)\|_{s,R_2(\underline t)|N}
 \quad\text{and}\quad
 \frac{\|\mathfrak C_{\rm out}^{>K}(t)\|_{s,R_2(t)|N}}{M_E(t)} .
\ee
The suprema of the respective coefficients contribute to $E_*,\beta_2,\delta$. In particular, a term bounded by $\theta\varepsilon_N(t)$ in the upper conversion contributes at most $\theta$ to $\delta$, independently of $G(t)$. At a radius or cutoff outside this range we use~\autoref{thm:commuted-energy-fixed} with the full commutator.

\paragraph{Improvement between consecutive comparison times and at exits.}
On each compact interval starting at $t_0$ we require both tests uniformly for every finite $N$ covering all orders and shifts on that interval.
\begin{enumerate}
\item\label{it:bootstrap-sums} The normalized bounds obey~\eqref{eq:common-rows} with coefficients meeting the criterion~\eqref{eq:common-determinant} of~\autoref{prop:coupled-improvement} below. The estimates for the frame, the zeroth order and the other low orders improve to their targets on the same interval. We take continuous target amplitudes on each open passage, with finite one-sided limits and separate tests at every discontinuity.
\item\label{it:bootstrap-jumps} At each increase of the cutoff and at each jump of a radius or target amplitude, the old bounds evaluated at the new radii and divided by the new amplitudes, together with the contributions of any additional spatial derivatives, lie strictly below the bootstrap bounds. We include the one-sided limits of the low-order bounds in this test.
\end{enumerate}
The first test must follow from the bootstrap bounds alone. The second uses the estimates up to the left trace and continuity of each derivative on the exit ball.

\paragraph{The two coefficients of the coupling.} The product $\beta_1\beta_2$ enters the determinant, while each coefficient separately multiplies an initial or source contribution.
\begin{proposition}[Simultaneous improvement of the pointwise and energy bounds]\label{prop:coupled-improvement}
Suppose that under $P,E\leq2$ the estimates on a finite interval give
\bel{eq:common-rows}
 P\leq P_*+\alpha P+\beta_1 E,\qquad
 E\leq E_*+\beta_2 P+\delta E,
\ee
 with nonnegative coefficients. For $\alpha,\delta<1$ and $\Delta=(1-\alpha)(1-\delta)-\beta_1\beta_2>0$, one has
\be
 P\leq\frac{(1-\delta)P_*+\beta_1 E_*}{\Delta},\qquad
 E\leq\frac{\beta_2 P_*+(1-\alpha)E_*}{\Delta}.
\ee
 Under these sign conditions one obtains $P,E\leq1$ uniformly in the truncations if for each admissible truncation
\bel{eq:common-determinant}
 \max\big((1-\delta)P_*+\beta_1 E_*,(1-\alpha)E_*+\beta_2 P_*\big)\leq\Delta .
\ee
\end{proposition}

\begin{proof}
We multiply the first inequality by $1-\delta$ and add $\beta_1$ times the second to eliminate $E$. Interchanging their roles eliminates $P$.
\end{proof}

\subsection{Nonlinear continuation}
\label{subsec:exit-closure}

\paragraph{Initial margins and geometric conditions.}

We retain the domains and margins~\eqref{eq:rolling-strengthened} of~\autoref{thm:rolling-existence-conditional}, taking both bootstrap frame bounds strictly above those of~\autoref{prop:frame-data} under its hypotheses. In the oscillatory regime we test the bounds up to each time reached by the solution and both traces at switches as in~\autoref{subsec:common-bootstrap}. A single Sobolev energy suffices on a final Kasner epoch.

On each Kasner segment we apply~\autoref{prop:linear-far-wall} up to the observation time. Once the next wall is identified, we use the relative velocity condition~\eqref{eq:incoming-log-speed} at $t_{2q}$ for that wall. We transfer it by~\eqref{eq:relative-kasner-end} and~\eqref{eq:mu-relative-bound} only through the orders covered by the source and entrance estimates. For an interrupted bounce the first test includes the interval from the entrance to the interruption, with the current profile in the recovery formulas. In particular, before dividing by the incoming normal speed on a ball we need a lower bound throughout that ball. A bound for its supremum alone does not suffice. The affine extension at $s_j$ in~\autoref{prop:joined} concerns a complete reflection. A direct passage contributes the identity.

\paragraph{Continuity at the changes of order.}
With bounded velocities, switches cannot accumulate on a compact interval since each complete bounce traverses at least $\hsub(t_e)/3$ in reference height. We argue by continuity between switches and induction across them.

For the solution, consider the two traces at the exit $t_{2q+2}$ of passage $q$. The count increases from $q$ to $q+1$. Thus $\hder$ can only increase, neither radius increases, and none of the amplitudes in~\eqref{std-rolling-high} decreases. On the common exit ball each old summand, divided by its new target, is at most its left limit divided by the old target. This also applies at an entrance, where the cutoff is unchanged. At an exit write $K_-,K_+$ for the cutoffs. Under the estimates of~\autoref{prop:velocity-input} at the pointwise radius, we restrict the sum in~\eqref{eq:velocity-full-tail} for the left trace at the exit. For each component $f$ with the truncations $K_\pm(f)$ of~\eqref{eq:velocity-shifts} and $0\leq\nu\leq3$, we obtain
\be
 \sum_{K_-(f)<j+\nu\leq K_+(f)}[\ehat^\nu f]_{j,z_+}
 \leq\sum_{j+\nu\geq K_-}[\ehat^\nu f]_{j,z_-}
 \leq C e^{-\delta K_-}
\ee
at every late exit. The constant is independent of the size of the jump. Since $K_-$ tends to infinity and the targets are bounded below, the old bound of one leaves a uniform margin below two. On the fixed interval containing the earlier exits, the finite-time estimate~\eqref{eq:finite-radius} gives a common radius $r_*>0$ and a uniform bound there. Taking $z_+\leq r_*/2$, every positive order gains at least a factor $z_+/r_*$ in the unshifted sum. For the shifted sums the same argument applies at $r_*/2$ by absorbing the fixed shifts in the geometric series. The terms with $j=0$ must be covered by the fixed-order bounds. An interrupted passage entails no change of cutoff.

For a variation we use~\autoref{prop:auxiliary-reference} when the reference radius permits it. {The first new order is $K_-$ for $\va',P',(P^{-1})'$ and $K_--1$ for $\vS',\vT',\vb'$. In~\eqref{eq:exit-tail} the gain $e^{-\sigma(1-\theta)K_-}$ combines with $e^{-\sigma\theta K_-}$ in~\eqref{eq:auxiliary-reference} to give $e^{-\sigma K_-}$ before the growth and Sobolev factors.} We take the integral truncation through the largest order required on the entire finite interval plus the Sobolev shift, starting at the initial time. A downward jump of its radius can only decrease the auxiliary energy at fixed truncation.

Alternatively, under the hypotheses of~\autoref{prop:direct-exit}, if the derivatives through order $K_-$ contribute at most one after normalization by the new amplitude, a contribution at most $1-\delta$ from the derivatives of orders $K_-+1,\ldots,K_+$, with fixed $0<\delta<1$, gives a right trace at most $2-\delta$. At a late exit this follows from~\eqref{eq:exit-tail} under~\eqref{eq:exit-growth} with $\kappa_{\rm ex}<\sigma(1-\theta)$. To sum these entries over all preceding exits in~\eqref{eq:admitted-input}, we also use the logarithmic bound following~\eqref{eq:admission-cost}. For a polynomial inverse radius this bound follows if $t_{2q+2}\lesssim t_{2q}^m$ with fixed $m$, since $q_j\lesssim t_{2q+2}$ and~\eqref{eq:maximum-pointwise-order} gives $K_-\asymp t_{2q}$ for fixed positive $\Cen\deltab$. For the square-root ridge rate,~\eqref{eq:finite-passage} gives this comparison with $m=2$, using only the preceding history. More generally, under the reference hypotheses of~\autoref{cor:free-velocity-derivatives},~\eqref{eq:rolling-duration-from-squeezing} gives $t_{2q+2}^\delta\lesssim t_{2q}$ by starting at the preceding exit and taking the limit from within the next bounce. Thus this comparison requires no independent bound on the ratio of successive exit times.

\paragraph{Estimates for the changes of variables at the two endpoints.}
We estimate the commutators arising from the changes between the weighted and symmetric variables at the endpoints in~\eqref{eq:independent-growth} for a variation solving the homogeneous linearized system of~\autoref{subsec:stability-statement}. Write $K=\Kmax(t)$ and select terms with more than $K-2$ derivatives on the coefficient. Assume the reference hypotheses of~\autoref{prop:velocity-input} and~\eqref{eq:five-choice}. For each $\kappa_0>0$ we can choose a nonincreasing radius $z$ with polynomially bounded inverse such that at all sufficiently late times we have
\be
 \|\mathfrak C_{\rm in}^{>K-2}(t)\|_{s,z|N}
 +\|\mathfrak C_{\rm out}^{>K-2}(t)\|_{s,z|N}
 \leq C_{\kappa_0}\varepsilon e^{-\kappa_0K}.
\ee
We choose $z$ below both the bound in~\eqref{eq:matrix-radius-limit} and the bound from the endpoint conversion below, using~\eqref{R2-val} with~\eqref{eq:energy-polynomial-choice}. The estimate holds uniformly in $N$, with either trace of $K$ at an exit.
\phantomsection\label{rates:use:14976}

Indeed, \eqref{eq:five-energy} and~\eqref{eq:finite-passage} give~\eqref{eq:reference-input} at a polynomial radius, with $a_*\leq A K$ and $\log t=o(K)$. At a smaller polynomial radius $r_1\leq\rho_1$ the proof of~\autoref{lem:reference-all} bounds the two conversion matrices of~\autoref{lem:energy-stable-conversion} in $G^\infty_{s,r_1}$ by $C(2+t)^m e^{\sigma_{\rm cv,1} a_*}$. In fact their entries use fixed products of the frame matrices, reference variables and their first derivatives, inverse powers of $\vbtot$ and exponential weights. We use compression for $\vbtot^{-1}$ and the small positive sums of the exponents for the weights. These bounds hold at every order, since the reference estimate is uniform in the truncation. At an exit we use $a_*\leq A K_-$ and $\log t=o(K_-)$, since $K_+\geq K_-$. We take $r_1$ nonincreasing with $-\dot r_1/r_1\geq c_1/(2+t)$ and initialize on the compact initial interval as in~\autoref{prop:variation-exponential}. The symmetric energy estimate in the proof of~\autoref{prop:auxiliary-reference} gives $\|Y\|_{G^2_{s,r_1|N}}\leq C\varepsilon e^{C_{\rm lin}a_*}$. Applying the full reverse conversion by the mixed product inequality bounds the input to the forward conversion as well.

For either commutator the sum of the selected Leibniz terms at $r_1$ is therefore bounded by $C\varepsilon(2+t)^{m'} e^{\sigma_{\rm cv,2}a_*}$, with fixed $m',\sigma_{\rm cv,2}$. Every selected term has total order at least $K-1$. Passing to $z\leq e^{-\sigma}r_1$ multiplies this bound by at most $e^{-\sigma(K-1)}$. Taking $\sigma>\kappa_0+\sigma_{\rm cv,2} A$ proves the estimate. Here $\sigma$ is a radius ratio for the linearized system, independent of the exponent in the nonlinear summation. For $\varepsilon>0$, the lower endpoint in~\autoref{subsec:normalized-estimates} costs at most $C_{\kappa_0} e^{-\kappa_0 K(\underline t)}G(t)\varepsilon/M_E(t)$. The upper endpoint costs at most $C_{\kappa_0} e^{-\kappa_0 K(t)}\varepsilon/M_E(t)$. Both ratios are bounded for the target in~\autoref{thm:rolling-linear-stability} with $2C\geq C_{\rm g}$. For zero initial variation both terms vanish by uniqueness. The proof uses the larger radius only for the reference and the symmetric linearized system.

Under the oscillatory reference hypotheses of~\autoref{prop:variation-exponential}, with only the exponential energy radius in~\eqref{eq:linear-ref-input}, the same argument bounds the two commutators at an exponentially small radius. Indeed, the proof of~\autoref{prop:variation-exponential} bounds the products at some radius $r_1=c_1 e^{-D_1H}$ by $C\varepsilon e^{C_1 H}$, with $H=1+\int_{t_0}^t\beta(v)\,dv$. Taking $z=r_1 e^{-(C_1+2\kappa_0)H}$ suffices since $K\geq2$. This last choice need not control a pointwise norm at a polynomial radius.

For the nonlinear solution the direct estimate~\eqref{eq:five-energy} requires no such changes of variables at the endpoints. We retain the term $\beta_1 E$ in~\eqref{eq:common-rows} unless the pointwise estimates are independent of this energy. We verify when $\beta_1=0$ for $4\leq n\leq9$ at the end of~\autoref{subsec:missing-directions}.

\paragraph{Proof of~\autoref{thm:rolling-existence-conditional}.}
\noindent{\bf 1.} \emph{Local existence and a finite endpoint.}
The construction in~\autoref{sec:rolling-existence} gives the initial development. The strict initial margins persist for a short time. Under~\eqref{eq:finite-geometric-test} we apply~\autoref{prop:two-restart} for the first assertion. For the last assertion,~\autoref{prop:kasner-integral} gives~\eqref{eq:finite-lie} with $m=N$ from $t_K$ and hence~\eqref{eq:finite-geometric-test} by Sobolev embedding. We apply the finite-order continuation statement of~\autoref{prop:two-restart}.

\vskip.2cm
\noindent{\bf 2.} \emph{The oscillatory regime.}
For the initial family in dimensions $4\leq n\leq9$ we will verify the estimates under~\eqref{eq:position-growth} in Steps~{\bf 1}--{\bf 6} of the proof of~\autoref{thm:cusp-closure} below. {For the dimension $3$ criterion, \autoref{prop:energy-through-restorations} below closes the provisional estimates of~\autoref{prop:continuation-observed-speeds} below up to the stopping rule.} Before testing any new incoming coefficient, the previous passages and the free evolution give the provisional energy and velocity bounds at its entrance. On intervals where the test remains small the proposition improves the reduced derivative bounds, including the bounds during an unfinished passage, and the same tail argument admits the new orders at each exit. The continuation criterion of~\autoref{prop:two-restart} therefore applies while its continuation bounds hold. For the general criterion we take a compact interval and a finite energy truncation covering all spatial derivatives in the pointwise norms and the required shifts on it. The prescribed initial margins start the bootstrap. Up to a first contact on a continuous piece, test~\ref{it:bootstrap-sums} and~\autoref{prop:coupled-improvement} give $P,E\leq1$ and improve the remaining low orders. This excludes contact. At every jump test~\ref{it:bootstrap-jumps} places the right traces strictly inside the bootstrap bounds. We restart the argument there, even when the cutoff is unchanged. Induction over the finitely many switches covers the whole interval, including a last incomplete passage.

The estimates are uniform in the integral truncation. Monotone convergence of the nonnegative energy sums gives~\eqref{std-rolling-en} at infinite order. On each finite interval the radii stay bounded away from zero and the amplitudes remain bounded. At any fixed integer order $m>n/2+3$, Step~1 of~\autoref{prop:restart-finite} now gives~\eqref{eq:finite-geometric-test}. We conclude by~\autoref{prop:two-restart}.\hfill$\square$

\subsection{Linearized stability and continuation}
\label{subsec:variation-closure}

\paragraph{Additional spatial derivatives and signed sums for a variation.}
In~\autoref{subsec:stability-statement} the reference bounds through $\Kmax$ allow us, under~\autoref{prop:velocity-input}, to apply~\autoref{prop:five-energy} before estimating the variation. This yields a polynomial radius independently of the variation tests. We use first the signed sum of the variations of the spatial derivative terms, then only incoming variations at selected entrances (\autoref{cor:linear-incoming} below), keeping~\eqref{eq:maximum-pointwise-order} throughout.

\begin{proposition}[Gevrey bounds for the first variation at a polynomial radius]\label{prop:linear-polynomial-impulses}
Let $U'$ solve the linearized vacuum equations and constraints on the oscillatory reference development of~\autoref{subsec:stability-statement}, with initial size $\varepsilon$ as in~\autoref{subsec:linearized-variables-reference}. In the setting of~\autoref{prop:velocity-input} for the reference, with~\eqref{eq:five-choice}, one can choose $z(t)=c(2+t)^{-D}$ with $c,D>0$ fixed so that for some $\kappa_0>0$, at late times and also with the old cutoff at an exit, one has
\bel{eq:linear-admitted-tail}
 \sum_{j+\nu\geq {K(t)-1}}[\ehat^\nu U'(t)]_{j,z(t)}
 \leq C\varepsilon e^{-\kappa_0K(t)},\qquad 0\leq\nu\leq3 .
\ee
For $v\leq w\leq t$ one sums the terms $\mathcal D_{A_i,l_i} I_i$ in~\eqref{eq:impulse-gradient-sum} up to $v$, varying both the fields and the wall integrals at fixed times. With
\bel{eq:linear-impulses}
 H_1(t)=\sup_{t_0\leq v\leq w\leq t}
 \Bigl\|\sum_{l_i\leq v}\big(\mathcal D_{A_i,l_i} I_i(\min(v,r_i))\big)'
 \Bigr\|_{G^\infty_{s,z(w)}(\Mcal_w)},
\ee
one may restrict the norm in~\eqref{eq:linear-impulses} to orders $j<J(w)$ of~\autoref{lem:last-window}. For either choice there exist fixed $M,C$ independent of the endpoint and of the variation such that
\bel{eq:variation-reduced}
 \|U'(t)\|_{G^\infty_{s,z(t)}}\leq C(2+t)^M(\varepsilon+H_1(t)).
\ee
\end{proposition}

In particular a bound $H_1(t)\leq C\varepsilon(2+t)^m$ with a fixed exponent suffices for the pointwise conclusion of~\autoref{thm:rolling-linear-stability}. We increase $\lambda$ and then $C$ in that theorem so that its radius is at most $z$ and the amplitudes dominate~\eqref{eq:variation-reduced}. This uses the positive lower bound for $\hder$ and keeps~\eqref{eq:maximum-pointwise-order} unchanged.

\begin{proof}
\noindent{\bf 1.} \emph{The two integral estimates.}
We denote the energy radius of the reference in~\autoref{prop:five-energy} by $R_{\rm ref}$ in this proof. The passage bound~\eqref{eq:finite-passage} and the oscillation estimate of~\autoref{cor:linear-energy-uniform} give $a_*\leq C K$ and $\log t+\log^+(1/r)=o(K)$, with the old cutoff throughout each passage. Thus~\eqref{eq:five-energy} gives~\eqref{eq:reference-input} at a polynomial radius, uniformly in the order. The proof of~\autoref{lem:reference-all} gives a polynomial lower bound for $\rho_1$. We fix $\sigma$ strictly above a uniform late upper bound for $(\sigma_{\rm cv}+C_{\rm lin})a_*/K$, using the growth exponent for $L$ in~\autoref{lem:reference-all}. We will choose $z$ below the energy radius of the variation. {We apply~\autoref{prop:auxiliary-reference} after fixing~\eqref{eq:five-choice}. This leaves $\sigma$ unrestricted from above.} The restriction $\sigma<(s-1)\log4$ in~\autoref{prop:five-energy} concerns the reference estimate alone. Its radius and its constants are now fixed.

Let $P,c_1$ be given by~\autoref{lem:reference-all}. At or below $\rho_1(t)=c_1\min((2+t)^{-P},R_{\rm ref}(t))$ the matrix and field sums in~\eqref{eq:ibis-balance} are bounded by $C(2+t)^{-2}$ for $t\geq t_*$. For the variation choose
\bel{eq:ibis-adapted-radius}
 \underline R(t)=\delta e^{-\sigma}\rho_1(t),\qquad
 R_2(t)=\underline R(t)\exp\Bigl(-\int_{t_*}^t C(2+u)^{-2}\,du\Bigr)
 \qquad(t\geq t_*) .
\ee
Here $0<\delta<1$ is fixed below. At a crossing in the minimum we may replace $\rho_1$ by the smooth minorant $c_1((2+t)^P+R_{\rm ref}^{-1})^{-1}$, which differs by at most a factor of two. Both powers are positive, so $-\dot{\underline R}/\underline R\gtrsim (2+t)^{-1}$. Then $e^\sigma R_2\leq\rho_1$ and the derivative of the logarithm of the radius absorbs the field cost. Since the integral is bounded, $R_2$ is comparable to $\delta e^{-\sigma}\rho_1$. This gives a polynomial lower bound for $R_2$.

At the initial endpoint the two terms in the size of the data bound $Y(t_0)$, including the first spatial derivatives, at a fixed smaller radius. On the compact interval up to $t_*$ the proof of~\autoref{prop:variation-exponential} gives an integral norm at most $C\varepsilon$ at a positive radius. We reduce $\delta$ once so that $e^\sigma R_2(t_*)$ lies below this radius, extending $R_2$ to the initial interval by its value at $t_*$. The matrix cost is integrable. At the final endpoint we apply the product estimate to the full change of variables $U'=LY$ in~\autoref{lem:reference-all}, including derivatives of $L$. Canceling the common factor of~\eqref{eq:exit-weights} in~\eqref{eq:auxiliary-reference} gives
\be
 \sup_N\|U'(t)\|_{G^2_{s,e^\sigma R_2|N}}
 \leq C\varepsilon(2+t)^{m_0} e^{(\sigma_{\rm cv}+C_{\rm lin})a_*(t)} .
\ee
For the weighted energy we use the algebraic identities of~\autoref{lem:energy-stable-conversion} at this same radius. The fixed shifts in the reference coefficients are bounded as in~\autoref{lem:reference-all}. After one fixed reduction of $\delta$, the positive derivative sums of the exponents and the relative positive derivative sum of $\vbtot$ are at most $1/2$. Expanding the exponentials and the inverse of $\vbtot$ about their point values bounds each conversion multiplier by $C(2+t)^m e^{C'a_*}$. This includes the terms with $P^{-1}$ and $X_iP$ in the conversion of the spatial derivatives. The product estimate therefore includes the outgoing commutator in~\eqref{eq:energy-commutator-package}, just as the initial conversion includes the incoming one. Since $a_*\gtrsim\sqrt{2+t}$ at late times, we obtain~\eqref{eq:ibis-polynomial-variation} with an exponent independent of $N$. For the pointwise estimate we use the preceding bound on $U'$ before the weighted conversion. Only now do we choose a power $z(t)=c(2+t)^{-D}\leq R_2(t)$ for the pointwise estimates. The ratio $z/(e^\sigma R_2)$ contributes at most $e^{-\sigma j}$ at order $j$. {For $j+\nu\geq K_--1$ the fixed shift gives $e^{-\sigma j}\leq e^{\sigma(\nu+1)-\sigma K_-}$}, where $K_-$ is the cutoff just before an exit. Summing with the polynomial factors of~\eqref{eq:missing-orders} costs at most $Cr^{-n/2}(2+t)^{m_1}(1+K_-)^{s(m_{\rm Sob}+3)}e^{-\sigma K_-}$ for $0\leq\nu\leq3$. The strict gap in the choice of $\sigma$ gives~\eqref{eq:linear-admitted-tail}. Starting at order zero gives finite full norms on every compact interval after a fixed reduction of $c$.

\vskip.2cm
\noindent{\bf 2.} \emph{The discarded forces.}
For a positive exponent $M$ put
\bse
\be
 B_M(t)=\sup_{t_0\leq w\leq t}(2+w)^{-M}\|U'(w)\|_{G^\infty_{s,z(w)}(\Mcal_w)} .
\ee
This quantity is finite by Step~1. At time $w$ the derivatives of the variation through order three in the same norm cost at most $C(2+w)^{M+m_2}(B_M(t)+\varepsilon)$. Indeed below $K$ each shift costs at most $K^s/z(w)$ and above it we apply~\eqref{eq:linear-admitted-tail}. For the reference we apply~\autoref{prop:velocity-input} at twice its energy radius, decreasing $z$ below that radius. The reference derivatives through order three then have polynomial bounds and its positive orders are smaller than any prescribed fixed inverse power by the initial choice of $D$.

Each discarded force differentiated once in the data contains just one varied factor, with at most two spatial derivatives. After one further spatial differentiation at most three derivatives of the variation occur. For the frame force two further differentiations are allowed. The reference factors with these shifts are bounded at $z$ by the bounds at twice the reference energy radius, decreasing $z$ once at the outset. The product estimate of Step~3 of~\autoref{prop:velocity-input} bounds these terms by
\be
 C(2+w)^{M+m_3}e^{-c_1(2+w)^\eta}\big(B_M(t)+\varepsilon\big)
\ee
\ese
for some $c_1>0$. On a complete reflected passage the differentiated normal energy identity gives the same type of bound for the reflection error, with $w$ replaced by the entrance time and a possibly smaller positive decay exponent. The divisor in~\autoref{prop:linear-depth} costs only a polynomial, including the term in which the divisor is varied. On a direct passage the full force has this decay. Thus for any fixed $M$ and any $\delta>0$ all these errors, even with fixed polynomial weights in the local times, have total cost at most $C_\delta\varepsilon+\delta B_M(t)$. We split the history at a sufficiently late fixed time, use the integral bound of Step~1 on the initial portion and sum the decreasing majorants on the rest. We use the uniform spacing of entrances and~\eqref{eq:finite-passage} for the passage integrals.

\vskip.2cm
\noindent{\bf 3.} \emph{Velocity defects and transfer of the other variables.}
Let $F$ collect $\vS,\vT$ and the frame and coframe matrices, and put $\ell_i=\log l_i$. We work on $\Mcal_w$ at $z(w)$ up to each $w\leq t$. We take the selected times up to a free time $w$. The estimate of Step~2 applies also to $2G(\vb,\vb')$ there. Indeed, varying the Hamiltonian constraint leaves an exponentially small wall factor in every term at a free time, as in~\autoref{cor:free-velocity-derivatives}. The weights $1+q_j$ and $(1+q_j)/d_j$ in~\eqref{eq:velocity-input-sum} cost only fixed powers of the local times by compression and~\eqref{eq:weighted-entrances}. Thus for every finite $K$ we have $\mathcal A(\vb')\leq C_{\delta,M}\varepsilon+\delta B_M(t)$. The spatial input $\mathcal A(\ehat\vb)$ is bounded at this radius by Step~4 of~\autoref{prop:velocity-input}, and $z(w)\Lambda$ is bounded by~\eqref{eq:rolling-derivative-factor}. Applying~\eqref{eq:rolling-gevrey-velocity} before letting $K$ tend to infinity gives
\bse
\be
 \|\vb'(w)\|_{G^\infty_{s,z(w)}(\Mcal_w)}
 \leq C\qnum(w)\big(C_{\delta,M}\varepsilon+\delta B_M(t)\big).
\ee
Here each reflection error enters at the selected time where it occurs. The constant $C$ is independent of $M,\delta$. In~\eqref{eq:upper-transfer} varying the first term at a complete reflected exit gives
\be
 e^{I_i L_i}\big(F'(l_i)+ I_i' L_i F(l_i)\big),\qquad
 I_i'=-\frac{w_{A_i}\cdot\vb'(l_i)}{C_{A_i}(l_i)}
 +\frac{(w_{A_i}\cdot\vb(l_i))C_{A_i}'(l_i)}{C_{A_i}(l_i)^2}
 +\text{error}.
\ee
The variation of the remainder has the bound in Step~2. Indeed the variation of the frozen-field error uses one derivative of the discarded frame equation at most, and each other varied term is multiplied by a discarded factor. We leave the variation of $\mathcal D_{A_i,l_i} I_i$ intact. The coefficient of $\|F'(l_i)\|$ in the difference from the identity is bounded by $C\qnum(l_i)\ell_i^2|w_{A_i}\cdot\vb(l_i,x_*)|$ as in Step~2 of~\autoref{prop:impulse-gradient}. By~\eqref{eq:weighted-entrances} it is summable. Telescoping and applying the discrete Gronwall inequality yields the bound at free times with a fixed polynomial factor and $H_1(t)$ added inside the parentheses.

For the positions the displacement contributes $C_{A_i}'/C_{A_i}-\mu'/\mu$ at entry. The identities for $\mu,X$ in Step~3 of~\autoref{prop:impulse-gradient} hold with a prime in place of $\ehat$, since the observation times are fixed. They bound the remaining terms on an unfinished bounce by the incoming bounds times a fixed polynomial, together with the errors of Step~2. The variation of the last spatial derivative term costs at most $2H_1(t)$. We conclude that
\be
 \|U'(w)\|_{G^\infty_{s,z(w)}}\leq C(2+w)^{m_4}
       \big(C_\delta\varepsilon+H_1(t)+\delta B_M(t)\big).
\ee
\ese
Here $m_4$ and $C$ are independent of $M,\delta$, since all powers involving $M$ were summed against the decreasing exponential.

\vskip.2cm
\noindent{\bf 4.} \emph{Restriction to the lower orders.}
Fix $M\geq m_4$ and let $w\leq t$ be late. On the last interval of~\autoref{lem:last-window} ending at $w$ we use its weights $\exp(\theta\min(j,J(w)))$ at radius $z(w)$. At the left endpoint the ratio of radii absorbs these weights, giving a polynomial times $\varepsilon+B_M(t)$. The number of selected portions is uniformly bounded. We vary the frozen formulas of Step~2 of that lemma at fixed times. Each product has one varied factor, and the estimates for inversion and composition require small homogeneous Gevrey seminorms only for the reference fields. We have these by the choice of $D,c$ and the comparison with the reference at twice its energy radius. Thus each portion preserves a polynomial bound times $\varepsilon+B_M(t)$, with $\theta$ decreased by a fixed factor if necessary. Indeed one outside derivative in~\eqref{eq:upper-transfer} costs at most $K^s/z(w)$ below the current cutoff. Above it the exponential decay in~\eqref{eq:linear-admitted-tail} absorbs even the largest weight $\exp(C(\log w)^2)$ since $K\gtrsim\sqrt{2+w}$ on this interval. For the differentiated discarded terms we use the third shift in~\eqref{eq:linear-admitted-tail}. Their exponential decrease in a positive power of $2+w$ also absorbs this weight.

For~\eqref{eq:linear-impulses} we split a crossing integral at the left endpoint, retaining the fields at the original entrance. The preceding portions are polynomially bounded times $\varepsilon+B_M(t)$ at the radius of that endpoint by~\eqref{eq:upper-primitive}, its first spatial derivative and~\eqref{eq:weighted-entrances}. On the remaining portions we use the same weighted estimate for the varied primitive through one spatial derivative. The final weight at $J(w)$ is at least $\exp(c_1(\log w)^2)$ for some $c_1>0$. Consequently for every $\nu_*>0$ we obtain
\bel{eq:linear-window-tail}
 \sum_{j\geq J(w)}[U'(w)]_{j,z(w)}
 \leq C_{\nu_*,M}(2+w)^{-\nu_*}(\varepsilon+B_M(t)).
\ee
The same bound holds for the sum in~\eqref{eq:linear-impulses} restricted to these orders, uniformly in its stopping time $v\leq w$. The total cost of this restriction is therefore at most $C_{\delta,M}\varepsilon+\delta B_M(t)$, using Step~1 on a fixed initial interval. Dividing the inequality of Step~3 by $(2+w)^M$ and taking the supremum, we absorb the terms in $\delta B_M(t)$ for sufficiently small $\delta$. This proves~\eqref{eq:variation-reduced}.
\end{proof}

\paragraph{Variations of the incoming wall coefficients.}
At the polynomial radius of~\autoref{prop:linear-polynomial-impulses}, $\mathcal D_{A_i,l_i}$ costs one derivative, hence a polynomial at a free time. To avoid multiplying these costs we estimate active components first on each group in~\autoref{lem:absent-wall}.

\begin{corollary}[Reduction of the linearized estimates to variations at entry]\label{cor:linear-incoming}
Under the hypotheses of~\autoref{prop:linear-polynomial-impulses}, fix an integer $g\geq1$ and $0<\alpha<1$. For each complete reflection $[l_i,r_i]$ let $v_i$ be the last Kasner start with $2+v_i\leq(2+l_i)^\alpha$, or $t_0$ if none exists. One retains $i$ if the list of reflected walls from $v_i$ through $A_i$ cannot be split into at most $g$ consecutive groups each omitting some wall among $1,\ldots,n-1$. The omitted wall may vary with the group. One uses $J$ from~\autoref{lem:last-window}. With $\mathcal I_g(t)$ the retained indices with $r_i\leq t$, one has
\bel{eq:linear-active-reduction}
 \|U'(t)\|_{G^\infty_{s,z(t)}(\Mcal_t)}
 \leq C_g (2+t)^{m_g}\Big(\varepsilon+
 \max_{i\in\mathcal I_g(t)}
 \|C_{A_i}'(l_i)\|_{G^\infty_{s,z(l_i)|\min(K(l_i),J(l_i))-1}(\Mcal_{l_i})}\Big).
\ee
The empty maximum is zero. The constants may depend on $\alpha$ and the reference bounds. The observation may interrupt a bounce.
\end{corollary}

\begin{proof}
\noindent{\bf 1.} \emph{One spatial derivative at an entrance.}
Write $\|\cdot\|_u$ for the full norm at $z(u)$ on $\Mcal_u$. Restriction to a later ball at its smaller radius has norm at most one. Put $k=\min(K(u),J(u))$ in this step. We keep $B_M(t)$ from Step~2 of~\autoref{prop:linear-polynomial-impulses}. For any $\delta>0$ and fixed $M$, let $E=C_{\delta,M}\varepsilon+\delta B_M(t)$, with $C_{\delta,M}\geq1$ large enough to include the summed errors of that step with the fixed polynomial weights below. All polynomial degrees outside those errors are independent of $M,\delta$. For each component $f'$ of $U'$ we have
\be
 \|f'\|_u+\|\ehat f'\|_u
 \leq C\big(1+k^s/z(u)\big)\|f'\|_{G^\infty_{s,z(u)|k-1}}+C E .
\ee
Indeed each shifted summand of order $j$ costs at most $(j+1)^s/z(u)$ times the summand of order $j+1$ before the shift. For $k\leq j+1<K(u)$ use~\eqref{eq:linear-window-tail} with $\nu_*$ larger than the polynomial degree of $K(u)^s/z(u)$. At sufficiently late times the coefficient of $B_M(t)$ is then at most $\delta$. For $j+1\geq K(u)$ use~\eqref{eq:linear-admitted-tail} with $\nu=1$. The bound above the cutoff without a shift follows in the same way with $\nu=0$. On the fixed earlier interval we use Step~1 of the proposition.

\vskip.2cm
\noindent{\bf 2.} \emph{First retaining all complete reflections.}
Let $c_i$ denote the truncated incoming norm in~\eqref{eq:linear-active-reduction}. Step~3 of the proposition bounds $\|\vb'(u)\|_u$ at free times by $C\qnum(u)E$. At a complete reflected exit, differentiate the quotient in that step once in space. By Step~1 applied to $\vb'(l_i)$ and $C_{A_i}'(l_i)$, the resulting bound for $I_i'(r_i)$ and $\ehat I_i'(r_i)$ on the exit ball is $C(2+l_i)^d(E+c_i)$ for some fixed $d$. Here and below we include the inverse of the reference wall coefficient and its derivative in the polynomial, using~\eqref{eq:upper-primitive} and the reference bounds. The frame and coframe equations in~\eqref{eq:upper-transfer} contain no spatial derivative of the wall integral. Their homogeneous factors differ from the identity by a summable sequence by~\eqref{eq:weighted-entrances}. Thus the frame variations at free times are bounded by a fixed polynomial times $E+\max c_i$ over preceding reflections.

The two terms in $(\mathcal D_{A_i,l_i} I_i)^\prime$ are $\mathcal D_{A_i,l_i} I_i'$ and $(\mathcal D_{A_i,l_i})' I_i$. The latter uses just the incoming frame variation. The number of terms is polynomial by~\eqref{eq:weighted-entrances}. Summing and using the transfer for $F'$ and the displacement formula in Step~3 of the proposition therefore gives the following bound at every free time $w\leq t$
\bel{eq:linear-all-incoming}
 \|U'(w)\|_w\leq C(2+w)^m\Big(E+\max_{r_i\leq w}c_i\Big).
\ee
On a subinterval starting at a free time we add the initial norm there inside the parentheses and restrict the maximum to complete reflections in that subinterval. Indeed we keep the global free estimate for $\vb'$, integrate $\del_t\va'=\vb'$ on the Kasner segments and include the remaining Kasner and direct passage errors in $E$.

If $w$ interrupts a bounce, we use~\eqref{eq:linear-all-incoming} at its entrance. While the height stays above $\hsub(l_i)/6$ we integrate the forces directly. Otherwise Step~3 of~\autoref{prop:impulse-gradient} bounds $\mu^{-1}$ by a polynomial throughout the part of the bounce up to the time under consideration. We use the varied formulas for $\mu,X$ and~\eqref{eq:upper-primitive} with one spatial derivative, estimating the differentiated incoming data by Step~1. In differentiating the errors we use the third shift as above. The transfer~\eqref{eq:upper-transfer} now gives~\eqref{eq:linear-all-incoming} at $w$, increasing $m$ once. We have used neither a future exit nor division by the velocity at the turn.

\vskip.2cm
\noindent{\bf 3.} \emph{Groups omitting one wall.}
At each entrance we restrict all earlier bounds to its ball and radius. In a group omitting $B$ we project $F'$ onto the list of~\autoref{lem:absent-wall}. This fixed projection annihilates both terms in $(\mathcal D_{A_i,l_i} I_i)^\prime$. It contains every active coefficient of the group. The coefficient of the incoming projected norm in the increment is at most
\bse
\be
 C\qnum(l_j)(\log l_j)^2
       |w_{A_j}\cdot\vb(l_j,x_*)| .
\ee
Indeed the exponential in~\eqref{eq:upper-transfer} contributes a multiple of $|I_j|$ in norm and the varied denominator contributes the displayed speed times the inverse coefficient squared and the reference norm of $F$. The varied numerator costs only a polynomial times $E$. By~\eqref{eq:weighted-entrances} and discrete Gronwall, all $c_j$ in the group are bounded by a polynomial times $E$ plus the initial projected norm times a constant. We use Step~2 once at the end of the group to recover the full variation for the next projection. Thus for every index omitted from the maximum in~\eqref{eq:linear-active-reduction} with $r_i\leq t$ we obtain
\be
 c_i\leq C_g(2+l_i)^{d_g}\big(E+\|U'(v_i)\|_{v_i}\big)
 \leq C_g(2+l_i)^{d_g}\big(E+(2+l_i)^{\alpha M}B_M(t)\big)
\ee
\ese
for late $i$. For the finitely many earlier indices we have $c_i\leq C\varepsilon$ from the compact interval estimate.

\vskip.2cm
\noindent{\bf 4.} \emph{Summation over earlier selected times.}
Choose $M$ so that $(1-\alpha)M>m+d_g$. Divide~\eqref{eq:linear-all-incoming} by $(2+w)^M$ before taking the supremum. Since $l_i\leq w$, the coefficient from the last term above is at most $C_g(2+l_i)^{m+d_g-(1-\alpha)M}$ for late omitted indices. We start sufficiently late to absorb this contribution, using Step~1 of the proposition on the fixed earlier interval, and then choose $\delta$ small to absorb the contribution from $E$. This proves~\eqref{eq:linear-active-reduction} with $m_g=M$.
\end{proof}

\paragraph{The pointwise test for a variation.}
Fix the solution and selected times before linearizing. Under~\autoref{prop:ann-radial}, $a_*\gtrsim\sqrt{2+t}$ at late times, so $C_0^{-1}e^{-C_0a_*}\leq R_2$ throughout for $C_0$ large if $R_2\geq c(2+t)^{-p'}$. By monotonicity at each truncation,~\eqref{std-rolling-en} implies~\eqref{eq:linear-ref-input} in this direction only.

For $\varepsilon>0$ we normalize the variation by its initial size as in~\autoref{subsec:normalized-estimates}, with strict initial margins {and pointwise orders through $\Kmax-1$ for $\va^\prime,P^\prime,(P^{-1})^\prime$ and $\Kmax-2$ for $\vS^\prime,\vT^\prime,\vb^\prime$}. We fix the incoming radii before increasing $\lambda$ and $C$ in~\autoref{thm:rolling-linear-stability} to reduce the radius of the conclusion. The bound~\eqref{eq:variation-exponential} is independent of $P$ and applies wherever its radius suffices. In~\autoref{cor:linear-incoming} it suffices instead to bound the retained maximum by $\varepsilon$ times a fixed polynomial.

With an auxiliary energy we include its normalized bound in $E$ and apply both tests of~\autoref{subsec:common-bootstrap}. When only the reference and the known integral bound enter the inhomogeneous terms, the first test reduces to
\bel{eq:linear-old-orders}
 P\leq P_*+\alpha P,\qquad 0\leq\alpha<1,\qquad 0\leq P_*\leq1-\alpha
\ee
on every interval where $P\leq2$. The inputs include $\mathcal A_{\rm cut}(\vb'/\varepsilon)$ in~\eqref{eq:admitted-output}, the integrated variations of the other components and the estimates inside the current passage. At a jump of $\Kmax$ with traces $K_\pm$, test~\ref{it:bootstrap-jumps} {includes orders $K_-,\ldots,K_+-1$ in the first group and $K_--1,\ldots,K_+-2$ in the second.} At every jump of a radius or amplitude we also test the previously controlled derivatives against the new targets. We take both traces at fixed reference times.

\paragraph{Proof of~\autoref{thm:rolling-linear-stability}.}
\noindent{\bf 1.} \emph{The oscillatory regime.}
For the initial family in dimensions $4\leq n\leq9$ we will prove the estimates under~\eqref{eq:position-growth} in Steps~{\bf 7} and~{\bf 8} of the proof of~\autoref{thm:cusp-closure} below. The weaker fixed-order assertion for $n=3$ is the logarithmic case of~\autoref{prop:three-uniform-variation} below, {applied to~\autoref{prop:energy-through-restorations} or~\autoref{cor:both-diagonal} below. Normalize by the initial pointwise norm when it is positive. For fixed $k$, extraction from~\eqref{eq:three-variation-reached-sum} costs $(k!)^s z_1^{-k}$, a fixed polynomial in time, so the logarithmic count gives~\eqref{eq:three-fixed-order-statement}. Neither the improved frame bound nor selection of the centers enters this argument.} For a general oscillatory reference we first apply~\autoref{prop:variation-exponential}. For zero initial variation uniqueness gives $U'=0$. Otherwise, on a bootstrap interval,~\eqref{eq:linear-old-orders} gives $P\leq P_*/(1-\alpha)\leq1$, or we apply~\autoref{prop:coupled-improvement} if an auxiliary energy is used. At an exit we apply the second test to the spatial derivatives below and above the previous cutoff for the variation, {using~\autoref{prop:exit-orders} with $d=1$ and $d=2$, respectively, for the two groups above.} The induction in~\autoref{subsec:exit-closure} now gives the pointwise estimate, including an observation inside a bounce. The constants are independent of the endpoint. Decreasing the energy radius preserves the integral estimate, so we may take $R_{\rm en}\leq R_\infty$.

\vskip.2cm
\noindent{\bf 2.} \emph{A final Kasner epoch.}
From $t_K$ to the finite endpoint $t_{\rm f}$, the reference satisfies~\eqref{eq:finite-lie} with $m=N$ by~\autoref{prop:kasner-integral} applied to~\eqref{eq:kasner-integral}. We use $V'=(g',[\hache\vK'],[F])$ with the first entry unweighted. In the fixed frame the algebraic change of variables bounds $g'(t_K)$ in $H^N$ and $\vK'(t_K)$ in $H^{N-1}$ by $C\varepsilon_N$. Since $F$ contains only first derivatives of $g'$ and lower orders, $\|V'(t_K)\|_{H^{N-1}}\leq C\varepsilon_N$.

The lower-order matrices in~\eqref{equa-dEABST} involve at most $D^2g,D\vK$ and lower derivatives of the reference. They are bounded in $H^{N-1}$ by~\eqref{eq:finite-lie}. For $j\leq N-1$ the commutators in~\eqref{eq:energy-evolution-commutators} pair $q$ derivatives of a structure coefficient with $j-q$ derivatives of $V'$, $0\leq q<j$. These coefficients involve at most $Dg$. The product estimates at order $N-1>n/2$ bound both contributions in $L^2$ by $C_{N,t_{\rm f}}\|V'\|_{H^{N-1}}$. Summing the symmetric energies with the fixed volume form and keeping the favorable lateral flux gives
\be
 c_{N,t_{\rm f}}\|V'\|_{H^{N-1}}^2\leq E_{N-1}\leq C_{N,t_{\rm f}}\|V'\|_{H^{N-1}}^2,\qquad
 \del_t E_{N-1}\leq C_{N,t_{\rm f}} E_{N-1}.
\ee
Gronwall's inequality controls $V'$ up to $t_{\rm f}$. By~\eqref{eq:two-recovery} we recover $Dg'$ in $H^{N-1}$, hence $g'$ in $H^N$. Differentiating the triangular decomposition gives $\va',P',(P^{-1})'$ in $H^N$. The frame brackets use one derivative, so $\vT'$ belongs to $H^{N-1}$, as do $\vS',\vb'$ by~\eqref{STab-expr}. All these norms are bounded by $C_{N,t_{\rm f}}\varepsilon_N$. The regular reference extension allows the same linear system to be continued at $t_{\rm f}$. In both regimes differentiation of $\vL=e^{-\vatot}$ gives $\vL'/\vL=-\vaptot$.\hfill$\square$

{
\paragraph{The first variation in dimension $3$.}
We can omit the third wall in the test on incoming variations. The reason is different for the two terms in~\eqref{eq:upper-transfer}. A spatial derivative introduced at wall $3$ cannot reach $C_3$ at any later reflection. An algebraic change at that wall can return to $C_3$ only through at least three further transfers. We now give the weaker criterion used in dimension $3$. It tests the incoming logarithmic derivatives, but does not require a separate uniform bound on the other shear and torsion components or a polynomial growth estimate of the linearized shear and torsion. The reference estimates in~\autoref{sec:three-bootstrap} and the fixed-order variation estimate are used in that order.

\begin{proposition}[Continuation and fixed orders of the variation with the observed normal speeds]\label{prop:continuation-observed-speeds}
Let $n=3$ and $\beta>2$. Take the prepared initial family, logarithmic thickness and switching levels of~\autoref{subsec:three-quadratic}. Use the data, domain and geometric margins of~\autoref{prop:three-first-only} below, with its provisional energy and free velocity estimates, the single-wall estimates and the reduced shifted bounds~\eqref{eq:velocity-shifts} (but not the two tests~\eqref{eq:three-profile-budgets}). The estimates for the previously reached part and the strict initial energy margin are needed in this implication. The provisional derivative and energy bounds are used only up to the observation; the incoming coefficient for a new passage is tested on its free entrance trace before its derivative is propagated through that passage. Keep the two frame bounds, use $\Xi_{\vS}=\deltab\hder$ for \emph{all} shear and torsion components in these estimates, and omit the separate order-zero bounds on them in~\eqref{std-rolling-zero} and~\eqref{eq:three-zero-target}. Use the cutoff, including its value just before an exit, in~\eqref{eq:three-frozen-cutoff-range}--\eqref{eq:three-frozen-energy-tail}. With $\ell_i=\log l_i$, $U_i$ as in~\autoref{lem:transport-normal-speed} and $\Lambda_{j,*}$ as in~\eqref{eq:log-center-sum}, suppose that, uniformly on the provisional intervals,
\bel{eq:observed-speed-profile}
 \sup_{l_i\leq t}
 \frac{\ell_i}{\Xi_{\vS}(l_i)}
 \sum_{j\leq i}(U_i+U_j)\Lambda_{j,*}=o_L(1).
\ee
Then the rolling estimates~\eqref{equa-allbounds} improve with the stated amplitudes, the energy bound~\eqref{std-rolling-en} holds uniformly in $N$, and the finite endpoint bound~\eqref{eq:finite-geometric-test} holds. For compatible variations normalized as in~\autoref{prop:three-uniform-variation} below, the fixed-order estimate~\eqref{eq:three-logarithmic-variation} holds on the same intervals. These conclusions require neither of the signed sums in~\eqref{eq:three-pair-shear}--\eqref{eq:three-pair-torsion} to be small.
\end{proposition}
\phantomsection\label{rates:use:15194}

\begin{proof}
\noindent{\bf 1.} \emph{At the entrance.}
Write $x_i=2+l_i$. For these rates, $\hcomp(t)\asymp(2+t)^{1/6}(\log t)^\beta$, while $\deltab t/\fsub(\deltab t)\asymp(\log t)^\beta$. The logarithmic count gives $\qnum(t)\lesssim(\log t)^{1+\beta/2}=o((\log t)^\beta)$ for $\beta>2$. Thus~\eqref{eq:inverse-radius-factor} gives $\hder(t)\asymp(2+t)^{5/6}$, uniformly in the observation time. In particular $\Xi_{\vS}(v)\gtrsim\Xi_{\vS}(l_i)$ for $v\geq l_i$. By the lower incoming speed~\eqref{eq:three-log-speed}, the diagonal term of~\eqref{eq:observed-speed-profile} gives $\Lambda_{i,*}\lesssim x_i^{4/3}\ell_i^{3\beta/2-1}$, so $z(l_i)\Lambda_{i,*}=o_L(1)$. The proof of~\autoref{cor:log-center-test} uses the energy through the free entrance and the active coefficient estimates of earlier passages only. Its shifted polynomial bounds use the common amplitude. In the energy calculation the undifferentiated rotation is orthogonal, its differentiated coefficients use the shifted bounds, and the unsuppressed order-zero wall term is controlled by the Hamiltonian constraint. Hence the individual bounds in~\eqref{std-rolling-zero} on shear and torsion are not needed in this calculation. The comparison~\eqref{eq:log-center-comparison} allows us to replace $\Lambda_{j,*}$ by $\Lambda_{j,1}$ in~\eqref{eq:observed-speed-profile}: the multiplicative errors are uniformly $o_L(1)$ and the additive errors, multiplied by $U_i+U_j$, are summable by the logarithmic count. This comparison uses the tail at the new entrance obtained before the incoming test, not a tail estimated using that test on the current bounce. Denote the resulting inner sum by $H_i$. The entrance estimate just obtained costs less than $x_i^{3/2}$ for large $L$. Step~{\bf 1} of~\autoref{prop:three-first-only} below with $\alpha=1$ therefore gives the inverse bound, the finite-order energy test of~\autoref{cor:active-finite-orders} and the propagation of the active derivative through the observed portion. Only the active coefficient can lose its exponential weight. Every other shear or torsion component in the discarded terms has a polynomial bound, including the shifts of~\eqref{eq:velocity-shifts}.

Throughout the proof the small quantity in~\eqref{eq:observed-speed-profile} is uniform over the entrances of the interval under consideration. For a family of such intervals one can take its supremum at each $L$ as a common upper bound tending to zero. Restriction to an earlier interval only decreases this upper bound. In particular we use the smallness once on the entire weighted sum. Summing a separate $o_L(1)$ over the passages would not justify the estimate.

\vskip.2cm
\noindent{\bf 2.} \emph{The last passage.}
Take norms at the observation radius on the current ball. At earlier exits only $\ehat f_j$ occurs in the derivative of the integral, up to summable errors. For the last passage put $z_i^{\rm in}=w_{A_i}\cdot\va(l_i)$. For a fixed $m$ sufficiently large,
\bse
\bel{eq:observed-speed-free}
 \sum_{j\leq i}\|\ehat f_j\|
 \lesssim \ell_i^m+\ell_i\sum_{j\leq i} U_j\Lambda_{j,1},
\ee
\bel{eq:observed-speed-phase}
 U_i\|\ehat z_i^{\rm in}\|
 \lesssim \sqrt{x_i}\,\ell_i^m+
    \sum_{j<i}U_i\,|G(w_{A_i},P(l_i,r_j)w_{A_j})|\,\Lambda_{j,1}
 \lesssim \sqrt{x_i}\,\ell_i^m+H_i .
\ee
\ese
Indeed $\|u_j\|\lesssim U_j$ by~\eqref{eq:three-log-speed} and the small positive orders as in~\autoref{lem:three-speed-tail} below. The quotient rule and~\eqref{eq:velocity-free-input} give~\eqref{eq:observed-speed-free}. For~\eqref{eq:observed-speed-phase} subtract $(l_i-t_0)$ times the velocity identity in~\autoref{prop:linear-accumulated-positions} from the position identity. After differentiation, the contribution of the final velocity is at most $Cx_i\ell_i^m$ before multiplication by $U_i$. The initial term costs at most $Cx_i\ell_i^m$ by the initial estimates and~\eqref{eq:rolling-whole-transport}. The rapidly decreasing defects transported from their own endpoints cost at most $C\sqrt{x_i}\ell_i^m$ by the same bound and ridge separation. The time factors on those defects involve only the earlier endpoints. In~\autoref{prop:single-wall-endpoints} the derivative of $\log\mu(l_j)$ costs at most $C\sqrt{x_j}\ell_j^m$ by~\eqref{eq:three-log-speed} and the free estimates. Apply~\eqref{eq:wall-pair-transport} to these terms, increasing $m$ for the count. The remaining displacement is~\eqref{eq:incoming-history}, to which we apply~\eqref{eq:transport-normal-speed}.

At a fixed observation time $v$ only the last passage can contribute a phase derivative. In~\eqref{eq:three-stop-identity} the variable $z_i$ denotes the incoming height $z_i^{\rm in}$. Since $f_i=-u_i/C_i$, the quotient rule gives, up to rapidly decreasing errors,
\be
 \|\ehat I_i(v)\|\lesssim \ell_i\bigl(
 \|\ehat u_i\|+U_i\Lambda_{i,1}
 +U_i\|\ehat z_i^{\rm in}\|+U_i(v-l_i)\|\ehat u_i\|\bigr).
\ee
Indeed the oscillation and the positive orders of the phase are small after extracting one derivative at radius $z(l_i)$, by~\eqref{eq:observed-speed-phase} and the entrance bounds. The duration estimate of~\autoref{cor:smaller-cutoff-energy} gives $v-l_i\lesssim x_i\ell_i^{3\beta}$. Thus $U_i\lesssim x_i^{-1/2}$ and $\|\ehat u_i\|\lesssim\ell_i^m$ bound the last term, including its prefactor, by $\sqrt{x_i}$ times a fixed power of $\ell_i$. This uses neither the exit time nor division by the normal speed at $v$. At a completed reflection the phase derivative is rapidly decreasing. Thus, for $i$ the last entrance reached by $v$ and $v_j$ the last time observed on passage $j$,
\bel{eq:observed-speed-primitives}
 \sum_{j\leq i}\|\ehat I_j(v_j)\|
 \lesssim \sqrt{x_i}\,\ell_i^m+\ell_i H_i=o_L(\Xi_{\vS}(v)).
\ee
No estimate after $v$ entered this calculation.

\vskip.2cm
\noindent{\bf 3.} \emph{The common amplitude.}
In~\eqref{eq:upper-transfer} the algebraic factors cost at most $\exp(C\sum_j\ell_j U_j)$, uniformly bounded by the proof of~\eqref{eq:three-causal-tail}. The additive term involves only the derivatives in~\eqref{eq:observed-speed-primitives} and bounded frame coefficients. Hence the full shear and torsion norm and the first derivatives of both frame matrices are $o_L(\Xi_{\vS}(v))$. The matrices themselves change by $o_L(1)$. Before the first entrance one uses the initial bounds and the free estimates. For the current velocity differentiate~\eqref{eq:upper-primitive}. The additional product $I_i\ehat C_i$ costs at most $CU_i(1+\Lambda_{i,1})$ by the logarithmic derivative and $C_i I_i=O(U_i)$ in norm. The other product costs at most $C\Xi_{\vS}(l_i)\|\ehat I_i\|$. Both are polynomial within the first line of~\eqref{eq:velocity-shifts} for $p>4$, also after one time integration for $\ehat\va$. Splitting off one derivative gains $z(v)$ in the positive orders. Together with the geometric bounds at order zero this gives the improvements as in Step~{\bf 3} of~\autoref{prop:three-first-only} below. For the order-zero frame bound the matrices change by $o_L(1)$ from their initial values; for the positive-order bound one separates one derivative, gaining $z(v)$, with the derivative norm bounded by the common amplitude. These margins are separate. The first-derivative estimates of the active coefficient through the old orders and the reduced first line of~\eqref{eq:velocity-shifts} have exponents fixed before $D_0$. The finitely many further shifts in its second line cost at most powers of $K^s/z$, and the high-order tail admits new orders by~\eqref{eq:three-frozen-energy-tail}, including the defects in the shifted sums. At a finite endpoint these estimates through order two imply~\eqref{eq:finite-geometric-test}. The uniform energy bound follows from the same argument as~\autoref{cor:active-finite-orders} and the recovery of the five weighted terms in~\autoref{prop:five-energy}; only the old cutoff is used before the exit. The strict constants can be fixed using the scaled initial data and the bounds on the previously reached part. In particular the proof does not improve the more restrictive bounds~\eqref{eq:three-zero-target}.

\vskip.2cm
\noindent{\bf 4.} \emph{The variation.}
The polynomial reference estimates and frame bounds just proved are precisely the inputs of~\autoref{prop:three-uniform-variation} below. Its proof uses the Hamiltonian bound on $|C_A|e^{-w_A\cdot\va}$ at order zero and the shifted reference bounds for the positive orders. It gives~\eqref{eq:three-logarithmic-variation} without the tests for polynomial growth of the linearized shear and torsion. No probabilistic estimate or estimate on a path continued past contact enters this proof. The stronger Gevrey estimates in the first assertion of~\autoref{thm:rolling-linear-stability} require separate control.
\end{proof}

The tests in this proposition are applied to the reached prefixes before the first derivative mark. In particular we need no estimate on the derivative of a newly active coefficient after that mark. The detection of that mark and the summation of its probability belong to the subsequent selection argument.
\subsection{Comparison of reference frames at a reached cut}
\label{subsec:diag-reference-comparison}

\paragraph{Constant changes of reference.} A constant diagonal change of reference preserves the weighted energy when the spatial derivative weights are transported as well. This permits comparison at a cut already reached, without changing the physical domains, the time of the cut or the number of derivatives admitted there.

\begin{proposition}[Invariance of the weighted energy under a diagonal change of reference]\label{prop:diag-covariant-rolling}
Fix positive spatially and temporally constant numbers $d_1,\ldots,d_n$ with $\prod_i d_i=1$. Change the reference by $\widetilde{\ehat}_i=d_i\ehat_i$ and retain the original domains $\Mcal_t$. For an ordered word $I=(i_1,\ldots,i_J)$ write $d_I=\prod_{j=1}^J d_{i_j}$, including $d_\varnothing=1$. In~\eqref{eq:rolling-Gevrey-energy} use the weights
\bel{eq:diag-rolling-word}
 \frac{R_2(t)^J}{d_I(J!)^s}
\ee
with the differentiating fields $\widetilde{\ehat}_i$. The resulting energy equals the original energy for every truncation, also for the first variation with the $d_i$ fixed. The same assertion holds for the weighted scalar terms at the pointwise radius. In~\eqref{eq:log-center-sum} one uses $z_i^{|I|}/(d_Id_l)$ in place of $z_i^{|I|}$. The resulting entrance test at the original times and with the original amplitude is unchanged.
\end{proposition}

\begin{proof}
The change in the STabLe variables is given by
\bse
\be
 \widetilde\ve_i=d_i\ve_i,\qquad
 \widetilde\va^i=\va^i-\log d_i,\qquad
 \widetilde\vb=\vb,\qquad \widetilde\vatot=\vatot,
\ee
\be
 \widetilde P^k_j=\frac{d_j}{d_k}P^k_j,\qquad
 \widetilde{\vS}_i{}^j=\frac{d_i}{d_j}\vS_i{}^j,\qquad
 \widetilde{\vT}^k{}_{ij}=\frac{d_id_j}{d_k}\vT^k{}_{ij}.
\ee
\ese
These follow from the fixed diagonal change in the orthogonalization, the shear and torsion definitions and the frame brackets. In particular, in the five terms of~\eqref{eq:rolling-Gevrey-energy-correct}, the factors in each scalar component cancel exactly. For instance the last term has exponential multiplier $d_k/(d_id_j)$ and differentiated frame coefficient multiplier $d_id_j/d_k$. The reference volume form is unchanged. For the derivatives $\widetilde{\ehat}_I=d_I\ehat_I$, so~\eqref{eq:diag-rolling-word} cancels the last factor, word by word. Differentiating with respect to the data at fixed $d_i$ gives the same identities with the variation convention of~\eqref{eq:rolling-Gevrey-energy-correct}.

For each wall, with $c_A=-w_A\cdot(\log d_1,\ldots,\log d_n)$, the identities read
\bel{eq:diag-rolling-walls}
 w_A\cdot\widetilde\va=w_A\cdot\va+c_A,\qquad
 \widetilde C_A=e^{c_A}C_A,\qquad
 \widetilde C_A^2e^{-2w_A\cdot\widetilde\va}=C_A^2e^{-2w_A\cdot\va}.
\ee
A logarithmic derivative on the nonzero set of $C_A$ is therefore multiplied by $d_Id_l$ for the word $Il$ in~\eqref{eq:log-center-sum}. This proves the assertion. Successive changes compose by taking the total diagonal relative to the original reference; neither an energy factor nor a new cutoff is introduced.
\end{proof}

The reference metric defining the balls, the normalized position used in~\eqref{eq:log-center-sum} and the geometric tests are still measured in the original reference. The wall levels at a switching time must be translated by $c_A$ if that time is to be preserved. In particular the unweighted frame matrices in the original reference are recovered by conjugation by the diagonal; a bound for the new entries alone is not a bound for the original entries with the same constant.

\paragraph{Free intervals.} The newly obtained margin must be propagated up to the next entrance without using the lower bound on the new coefficient in the differential equation.

\begin{proposition}[Preservation of wall margins on a reached free interval]\label{prop:rescaled-free-margin}
Let $r$ be a late exit and $[r,v]$ a reached portion of the following Kasner epoch, with all heights in the original reference at least $\hsub/4$ on the balls as in~\autoref{lem:rolling-wall-separation}. Use the provisional bounds through order two in the original reference, with polynomial growth in $2+t$ for these bounds and the two frame matrices. No lower bound on $C_A$ during this epoch is needed in the estimates below. Make a change as in~\autoref{prop:diag-covariant-rolling} at $r$, with $|\log d_i|\lesssim\log r$. If for some $\vartheta<1$ one has $\vartheta|\widetilde C_A(r)|\geq e^{-\hstop(r)}$ on $\Mcal_r$ for every wall, then for every fixed $\vartheta'\in(\vartheta,1)$, provided $r$ is sufficiently large, one has
\bel{eq:rescaled-free-wall}
 \vartheta'|\widetilde C_A(t)|\geq e^{-\hstop(t)},\qquad r\leq t\leq v,
\ee
on the balls. The choice of the lower bound on $r$ is independent of $v$ and of the length of the free interval.
\end{proposition}
\phantomsection\label{rates:use:15295}

\begin{proof}
The coefficient equations in~\eqref{Kasner-epoch-evol} contain only discarded sources on the free interval. Their absolute values, by the wall factorization and the order-two polynomial bounds, are at most a fixed polynomial in $2+t$ times $e^{-\hsub(t)/2}$. This estimate is made directly in the equations, with no division by a wall coefficient. By~\eqref{eq:diag-rolling-walls} and the polynomial bound on $e^{c_A}$, integration at each point of the decreasing balls gives, for every fixed $M>0$,
\bel{eq:rescaled-free-defect}
 \sup_{r\leq t\leq v}\|\widetilde C_A(t)-\widetilde C_A(r)\|_{L^\infty(\Mcal_t)}
 \lesssim_M (2+r)^{-M}.
\ee
Indeed one can integrate the upper bound to infinity. The right-hand side is $o(e^{-\hstop(r)})$ for $M$ sufficiently large. Since $\hstop$ is nondecreasing, the strict difference between $\vartheta$ and $\vartheta'$ proves~\eqref{eq:rescaled-free-wall}.
The shifted heights are at least $\hsub(t)/4-O(\log r)>0$ for late $r$. A strict ridge margin in the original reference also persists with a slightly smaller margin, since $\hsub(t)\leq\fsub(\vatot(t))$ and the mean height changes by $O(\log r)$. Compression is unchanged.
\end{proof}

If the provisional estimates through order three are used, the same argument applies after one fixed spatial differentiation of the free equations. Thus~\eqref{eq:rescaled-free-defect} holds also for the first derivatives in the original reference. By the quotient rule and the lower bound by a fixed multiple of $e^{-\hstop(r)}$ from the proof of~\eqref{eq:rescaled-free-wall}, we obtain
\bel{eq:rescaled-free-log}
 \sup_{r\leq t\leq v}
 \big\|\ehat_l\log|\widetilde C_A(t)|-
       \ehat_l\log|\widetilde C_A(r)|\big\|_{L^\infty(\Mcal_t)}
 \lesssim_M (2+r)^{-M}.
\ee
Here the constants may depend on the fixed order but not on the next entrance time. In particular no new large first logarithmic derivative is produced on this part of the free interval. This also follows for a fixed higher order if the corresponding shifted bounds are available; it is not yet a comparison of the full sums with time-dependent truncation.

Under the shifted bounds~\eqref{eq:velocity-shifts} and the tail~\eqref{eq:velocity-full-tail}, the analogous comparison holds at the observation Gevrey radius, not just at a fixed order. More precisely, for $F=(\vS,\vT,\vb,P,P^{-1})$, if the unshifted and shifted norms through three additional derivatives are polynomially bounded on the reached portion of the free interval and the positive seminorm of the exponents is $o(1)$ at $z(u)$, then
\bel{eq:common-free-gevrey}
 \|F(t)-F(r)\|_{G^\infty_{s,z(t)}(\Mcal_t)}
 +\|\ehat(F(t)-F(r))\|_{G^\infty_{s,z(t)}(\Mcal_t)}
 \lesssim_M(2+r)^{-M}.
\ee
Indeed, in the free equations the product estimates and~\eqref{eq:relative-gevrey-exponential-summed} bound every discarded source and its first derivative by a polynomial times $e^{-\hsub/2}$ at $z(u)$. This uses the order-two source structure and at most three shifts, with no division by a wall coefficient. Restrict to $\Mcal_t$ and use the nonincreasing radius $z(t)$ before integrating. The energy tail supplies the shifts beyond the admitted order, and the same proof at the old cutoff applies to the left trace. The polynomial bounds through the shifts are provisional here; in particular this argument does not supply the energy estimate from the initial slice by itself.

The cost of returning to the original reference matters at subsequent bounces. For $n=3$, write $S=\vS_1{}^2$ and $T=\vT^1{}_{23}$ in this paragraph. For a diagonal $(k^{-2},k,k)$, the changes are $\widetilde S=k^{-3}S$ and $\widetilde T=k^4 T$. If one chooses $k^3=|S(l,x_*)|/(c e^{-\hstop(l)})$ at an entrance $l$, with $c>0$ fixed, an outgoing margin $|\widetilde T(r)|\gtrsim e^{-\hstop(r)}$ only implies
\bel{eq:diag-rolling-inverse-cost}
 |T(r)|^{-1}\lesssim |S(l,x_*)|^{4/3}
 \exp\big(\tfrac43\hstop(l)+\hstop(r)\big).
\ee
In the original reference the estimate of the algebraic factors in Step~{\bf 3} of~\autoref{prop:continuation-observed-speeds} uses the sum of $\|I_i\|$, bounded at completed bounces by the sum of $U_i\|1/C_i\|$ at the entrance radius. It is not invariant under independent changes of reference unless the factors in the transfer operator are transformed too. In particular~\eqref{eq:diag-rolling-inverse-cost} does not imply the bound $\|1/C_i\|\lesssim\ell_i$ used there.

\paragraph{Successive changes measured in the original reference.}
Let $d_i$ denote the total diagonal relative to the original reference, not the change relative to the last reference. For constant diagonal factors on each observed passage, the exact wall integral transforms by
\bel{eq:diag-impulse-common}
 \widetilde I_i(v)=e^{-c_{A_i}}I_i(v),\qquad
 \ehat_l I_i(v)=\frac{e^{c_{A_i}}}{d_l}\widetilde{\ehat}_l\widetilde I_i(v).
\ee
Indeed $2\widetilde C_A\widetilde W_A=e^{-c_A}2C_AW_A$ by~\eqref{eq:diag-rolling-walls}. Thus the transfer~\eqref{eq:upper-transfer} may be written for the original components at every cut, with the original $I_i$ and the original $\mathcal D_{A_i,l_i}$. No product of the successive diagonal factors is needed. A multiplication of the conjugated transfer maps would give exactly the same expression since the consecutive changes of component coordinates cancel at their common cut.

\begin{proposition}[Algebraic propagation in the original reference]\label{prop:diag-common-propagation}
Let $n=3$. Consider a sequence of reached passages with~\eqref{eq:upper-transfer} in the original reference, including the free increments and the summable remainders. Assume that the initial fixed-frame norms and the sum of the norms of the remainders, also with one derivative for the frame and its inverse, are uniformly bounded. All norms in this statement are at the observation radius on the observation ball, including for fields evaluated at earlier times. Set
\bel{eq:common-impulse-budgets}
 \aligned
 A_{\rm g}(v)&\coloneqq\sum_{A_i=1,\ l_i\leq v}\|I_i(v_i)\|,&
 B_{\rm g}(v)&\coloneqq\sum_{A_i=1,\ l_i\leq v}\|\ehat I_i(v_i)\|,\\
 A_{\rm s}(v)&\coloneqq\sum_{A_i\ne1,\ l_i\leq v}\|I_i(v_i)\|,&
 B_{\rm s}(v)&\coloneqq\sum_{A_i\ne1,\ l_i\leq v}\|\ehat I_i(v_i)\|.
\endaligned
\ee
where $v_i$ is the last observed time on passage $i$. If $A_{\rm s}$ is bounded uniformly, then
\bse
\bel{eq:common-frame-propagation}
 \|(P,P^{-1})(v)\|\lesssim 1,\qquad
 \|\ehat(P,P^{-1})(v)\|\lesssim1+B_{\rm s}(v),
\ee
\bel{eq:common-torsion-propagation}
 \|\vT(v)\|\lesssim1+B_{\rm s}(v),\ee
\bel{eq:common-shear-propagation}
 \|\vS(v)\|\lesssim1+B_{\rm g}(v)+A_{\rm g}(v)(1+B_{\rm s}(v)).
\ee
\ese
If $A_{\rm s}=o_L(1)$ and the sum of the frame remainders is $o_L(1)$, the frame and its inverse differ from their initial values by $o_L(1)$. The constants are independent of the number of changes of diagonal and the order of truncation. No smallness assumption on $A_{\rm g}$ is used.
\end{proposition}

\begin{proof}
\noindent{\bf 1.} \emph{The algebraic maps.}
The assertion follows from a finite grading, not from an estimate of the product of the individual operator norms. In the symmetry maps in~\eqref{Sdom}--\eqref{Tdom} the grade $i-j$ of $\vS_i{}^j$ and the grade $i+j-k$ of $\vT^k{}_{ij}$ each increase by one. The former ranges from $-2$ to $-1$ and the latter from $0$ to $4$, using antisymmetry of the lower indices. On the frame and inverse frame the grades are, respectively, the column index and the negative row index, each increasing by one by~\eqref{Edom} and its inverse. Each of these four blocks is preserved by symmetry transfers. On the gravitational wall the algebraic map is zero except for the map from torsion to shear.

Consequently any product of three symmetry generators in either frame block, of two in the shear block, or of five in the torsion block vanishes. The product of their exponentials on any subinterval is bounded by $C(1+A_{\rm s})^2$, $C(1+A_{\rm s})$, or $C(1+A_{\rm s})^4$, respectively. To see the bounds expand the finite polynomials, retain the order of the factors, and use the product inequality at the observation radius. The sum of monomials of degree $d$ is bounded by $C_d A_{\rm s}^d$, including repeated indices within one exponential. There is no constant raised to the number of passages. Differentiating a product in a frame block replaces one factor $I_i$ by $\ehat I_i$ and gives a bound $C(1+A_{\rm s})B_{\rm s}$. The same estimates hold on a subinterval beginning at any insertion of an error.

\vskip.2cm
\noindent{\bf 2.} \emph{The affine sources.}
By~\eqref{Edom} the differentiated wall integral does not enter the frame equation as an affine source and the gravitational wall does not act on either frame block. The preceding product estimates, including propagation of the differentiated errors, give~\eqref{eq:common-frame-propagation} and the assertion about the difference from the initial matrices.

In~\eqref{eq:spatial-impulse-operator}, the affine source at a symmetry wall enters only torsion, and that at the gravitational wall enters only shear. The norms of the frozen fields multiplying $\ehat I_i$ are bounded by the frame estimate just proved. The torsion block therefore gives~\eqref{eq:common-torsion-propagation}. For the shear block, the gravitational algebraic increment is $I_i L_1\vT(l_i)$, since $L_1^2=0$. Each such increment is propagated only by the subsequent symmetry maps in the shear block. Summation gives~\eqref{eq:common-shear-propagation}. All arguments concern actual integrals up to the observation; a last incomplete passage contributes just its partial integral.
\end{proof}

\paragraph{The diagonal which protects the two symmetry walls.}
In dimension $3$, take $S=\vS_1{}^2$, $T=\vT^1{}_{23}$, $Q=\vS_2{}^3$ in this paragraph. The two-parameter diagonal
\bel{eq:common-positive-diagonal}
 (d_1,d_2,d_3)=(k^{-2}/g,k/g,kg^2),\qquad k,g>0,
\ee
gives $\widetilde S=k^{-3}S$, $\widetilde Q=g^{-3}Q$, $\widetilde T=k^4g^2T$. In particular $|T|^3|S|^4|Q|^2$ is unchanged at a cut. With prescribed positive lower bounds $\tau_1,\tau_2,\tau_3$ on the three transformed components, a choice with $k,g\geq1$ exists precisely when
\bel{eq:common-positive-feasible}
 |S|\geq\tau_2,\qquad |Q|\geq\tau_3,\qquad
 |T|^3|S|^4|Q|^2\geq\tau_1^3\tau_2^4\tau_3^2 .
\ee
Indeed, the maximal admissible $k^3,g^3$ are $|S|/\tau_2,|Q|/\tau_3$. These maximize the transformed torsion without changing the signs. This test is performed at one reached point; it is not an invariant of the evolution along a trajectory. If these original components have polynomial upper bounds and the $\tau_A$ have polynomially bounded inverses, the resulting \emph{absolute} factors have polynomial upper and lower bounds. Thus this choice, made at the center and kept constant on the ball, never accumulates a factor from earlier changes. A strict margin at the center extends to the ball under the spatial oscillation estimate~\eqref{equa-spa-flucta} for the exponents and the polynomial derivative bounds and rapidly decreasing spatial radius for the coefficients.

\begin{corollary}[Frame bounds under successive restorations of the gravitational wall]\label{cor:common-frame-restarts}
Consider the reached prefixes of~\autoref{prop:continuation-observed-speeds}, using its free velocity and phase estimate~\eqref{eq:observed-speed-phase}, the entrance tail estimate in Step~{\bf 1} of~\autoref{cor:log-center-test}, its polynomial bounds with the shifted derivatives and the transfer remainders through one derivative. Replace its lower bound on the original active coefficient by a strict lower bound in a reference of the form~\eqref{eq:common-positive-diagonal}, with $k,g\geq1$ relative to the original reference and polynomially bounded factors. Require the active lower bound on the reached balls in that reference. Keep the entrance derivative test~\eqref{eq:observed-speed-profile}, measured in the original reference or equivalently by the transported weights of~\autoref{prop:diag-covariant-rolling}. Then the frame and inverse frame improve their order-zero bounds in the original reference. Their first derivatives and the torsion norm satisfy the bounds required by the common amplitude $\Xi_{\vS}$, independently of the size and number of the gravitational wall restorations.
\end{corollary}
\phantomsection\label{rates:use:15392}

\begin{proof}
The original two symmetry coefficients are at least as large in modulus as the transformed ones. Hence their inverses in the original reference cost at most $C\ell_i$ by the expansion at order zero used before~\eqref{eq:observed-speed-free}. The partial wall integral estimate now gives $\|I_i(v_i)\|\lesssim\ell_i U_i$ for $A_i=2,3$, plus the rapidly decreasing errors. By the logarithmic count and the upper normal velocity bound (a power of $\log l_i$ times $l_i^{-1/2}$ suffices), $A_{\rm s}=o_L(1)$, including the last partial integral. The estimate in Step~{\bf 2} of~\autoref{prop:continuation-observed-speeds}, restricted to the symmetry integrals in its left-hand side, yields
\bel{eq:common-symmetry-first}
 B_{\rm s}(v)\lesssim\sqrt{x_i}\ell_i^m+
 \ell_i\sum_{j\leq i}(U_i+U_j)\Lambda_{j,1}
 =o_L(\Xi_{\vS}(v)),
\ee
where $i$ is the last reached entrance, as in~\eqref{eq:observed-speed-primitives}. Indeed its quotient and phase estimates for the current integral use only the inverse of the current coefficient; the earlier displacement terms use the logarithmic derivatives of all earlier coefficients with their original speeds. In the entrance tail estimate of~\autoref{cor:log-center-test}, before division by the central coefficient, we increase the constant in $J_i^*$ to obtain arbitrary polynomial accuracy. Dividing by the original central coefficient, whose inverse now has a fixed polynomial bound, only changes the required accuracy. The diagonal term of~\eqref{eq:observed-speed-profile} still gives $z(l_i)\Lambda_{i,*}=o_L(1)$. The geometric series in Step~{\bf 2} of that corollary then proves the same comparison~\eqref{eq:log-center-comparison}. Their logarithmic derivatives themselves are unchanged in the original reference. No bound by $C\ell_j$ for the inverse of a gravitational coefficient is used here. Apply~\autoref{prop:diag-common-propagation}. The homogeneous frame seminorm follows by separating a first derivative and gaining $z(v)$, with the unchanged energy tail for orders above the old cutoff.
\end{proof}

In particular the remaining shear estimate involves the single quantity
\bel{eq:common-gravitational-test}
 \frac{B_{\rm g}(v)+A_{\rm g}(v)(1+B_{\rm s}(v))}{\Xi_{\vS}(v)} .
\ee
Here the gravitational integrals and their derivatives are measured in the original reference, via~\eqref{eq:diag-impulse-common}. At a restored gravitational wall the bound for $1/C_i$ in that reference costs $k_i^4g_i^2\ell_i$, not $\ell_i$. For a completed gravitational passage, the normal identity and quotient rule give
\bel{eq:common-gravity-complete}
 \|I_i(r_i)\|\lesssim k_i^4g_i^2\ell_i U_i,qquad
 \|\ehat I_i(r_i)\|
 \lesssim k_i^4g_i^2\ell_i
       (\|\ehat u_i\|+U_i\Lambda_{i,1})
\ee
up to rapidly decreasing errors. The last, partial integral also has the incoming phase term of~\eqref{eq:three-stop-identity}; the factor $k_i^4g_i^2$ multiplies that term as well. If the restored coefficients and the phase estimates are to imply~\eqref{eq:common-gravitational-test} with $o_L(1)$, this factor must be accounted for. The improvement of the frame estimates does not require that implication.

\paragraph{Control of the restoration cost and of the last passage.}
At a gravitational passage $j$ write $\kappa_j=k_j^4g_j^2$ for the scalar amplification in the reference used there, relative to the original reference. For Bruno's choice at a preceding reached cut $l$, with $k^3=|S(l,x_*)|/\tau$ and $g^3=c_0/\tau$ (when $|Q(l,x_*)|\geq c_0$), the cost is exactly
\be
 \kappa_j=c_0^{2/3}|S(l,x_*)|^{4/3}\tau^{-2}.
\ee
We use a nondecreasing function $M_{\rm g}\geq1$ bounding the absolute amplification, and a nondecreasing function $H\geq1$ bounding the incoming logarithmic derivatives divided by $\sqrt{2+l_j}$. The functions below measure estimates on reached fields; they do not prescribe additional initial regularity.

\begin{proposition}[Gravitational integrals from the incoming logarithmic derivatives]\label{prop:common-gravity-entrances}
Under the provisional hypotheses of~\autoref{cor:common-frame-restarts} other than the entrance derivative test, suppose that at all the reached entrances, including the current one,
\[
 \kappa_j\leq M_{\rm g}(l_j)\quad(A_j=1),\qquad
 \Lambda_{j,*}\lesssim\sqrt{x_j}\,H(l_j),\qquad x_j=2+l_j.
\]
Assume that the comparison of the center and ball norms in~\eqref{eq:log-center-comparison} is available with the polynomial inverse bound of~\autoref{cor:common-frame-restarts}. For the logarithmic family with $\Xi_{\vS}(t)\asymp(2+t)^{5/6}$, suppose that $\sqrt{2+t}\, M_{\rm g}(t)(\log t)^m/\Xi_{\vS}(t)$ and $M_{\rm g}(t)H(t)(\log t)^m/\Xi_{\vS}(t)$ are $o_L(1)$ uniformly for $t\geq t_0$, for each fixed $m$. Then
\bel{eq:common-gravity-weighted}
 \begin{aligned}
 &\sum_{j<i,\ A_j=1}\kappa_j\ell_j U_j\Lambda_{j,1}\\
 &\quad+\mathbf{1}_{A_i=1}\kappa_i\ell_i
        \sum_{j\leq i}(U_i+U_j)\Lambda_{j,1}
       =o_L(\Xi_{\vS}(v)).
 \end{aligned}
\ee
Here $i$ is the last entrance reached by $v$; its exit need not be reached. Moreover $A_{\rm g}(v)=o_L(1)$ and the quotient in~\eqref{eq:common-gravitational-test} is $o_L(1)$. These estimates are independent of the order of truncation and the number of reference changes.
\end{proposition}
\phantomsection\label{rates:use:15441}

\begin{proof}
\noindent{\bf 1.} \emph{The incoming derivatives.}
The center comparison gives $\Lambda_{j,1}\lesssim\sqrt{x_j}H(l_j)$, after increasing the fixed accuracy $N$ in~\eqref{eq:log-center-comparison}. The same bound holds at the center. By the bound for $U_j$ in~\autoref{lem:transport-normal-speed} and $l_j\leq l_i$, one has, for a fixed sufficiently large $m$,
\be
 U_j\Lambda_{j,1}\lesssim H(l_i)\ell_i^m,\qquad
 U_i\Lambda_{j,1}\lesssim
 \sqrt{x_j/x_i}\,H(l_i)\ell_i^m
 \leq H(l_i)\ell_i^m.
\ee
In particular the derivatives of the preceding phases do not require a stronger estimate than the derivatives at completed exits. Taking the two sums in~\eqref{eq:common-gravity-weighted} and absorbing the number of terms into a power of $\ell_i$ gives the bound
\be
 C M_{\rm g}(l_i)H(l_i)\ell_i^m.
\ee
Division by $\Xi_{\vS}(v)\gtrsim\Xi_{\vS}(l_i)$ proves~\eqref{eq:common-gravity-weighted}. Since $M_{\rm g}\geq1$, the very same calculation without the amplification proves the entrance test~\eqref{eq:observed-speed-profile}, uniformly at every reached entrance. The estimate uses the actual incoming velocities; no derivative of a coefficient at a future exit occurs.

\vskip.2cm
\noindent{\bf 2.} \emph{The other terms of the wall integrals.}
The quotient and phase estimates in Step~{\bf 2} of~\autoref{prop:continuation-observed-speeds} use the inverse coefficient at the entrance of the passage being estimated. For a gravitational passage it is bounded by $C\kappa_j\ell_j$ instead of $C\ell_j$. The earlier displacement terms in~\eqref{eq:observed-speed-phase} are in the original reference and use $\Lambda_{j,1}$ without an additional amplification. Thus, with the same fixed powers of $\ell_i$ enlarged to cover the count, the contribution to $B_{\rm g}$ besides~\eqref{eq:common-gravity-weighted} is bounded by
\be
 C M_{\rm g}(l_i)\sqrt{x_i}\ell_i^m.
\ee
In particular this bounds the term involving the duration of the last passage by the phase strip identity, not by division by the velocity at the observation time. For $A_{\rm g}$ use the partial order-zero estimate $\|I_j(v_j)\|\lesssim \kappa_j\ell_j U_j$, with the rapidly decreasing errors. On a dyadic block of entrances $D\leq x_j<2D$, this costs $C D^{-1/2}M_{\rm g}(2D) (\log D)^m$. For the present logarithmic family $\Xi_{\vS}(t)\asymp(2+t)^{5/6}$, so the first rate comparison bounds this by $C D^{-1/6}$; summation from $2+t_0$ gives $A_{\rm g}(v)=o_L(1)$. Finally~\eqref{eq:common-symmetry-first} and~\autoref{prop:diag-common-propagation} yield the assertion about~\eqref{eq:common-gravitational-test}.
\end{proof}

\paragraph{Choice of the absolute factors.}
At a cut with prescribed transformed thresholds $\tau_1,\tau_2,\tau_3$, one may also impose $\kappa\leq M_{\rm g}(l)$. The exact feasibility criterion with this cap is
\be
 |S|\geq\tau_2,\qquad |Q|\geq\tau_3,\qquad
 |T|\min\Big(M_{\rm g}(l), (|S|/\tau_2)^{4/3}(|Q|/\tau_3)^{2/3}\Big)\geq\tau_1 .
\ee
Indeed $\log \kappa=4\log k+2\log g$ takes every value between zero and its maximum on the admissible rectangle for $(\log k,\log g)$. This supplies an absolute choice at each cut, independently of the preceding choices. The criterion is not a persistence result.

For the logarithmic family, if at the reached cuts $|S|+|Q|\lesssim (2+l)^\eta$, $\tau_A^{-1}\lesssim\log l$, and $\Lambda_{j,*}\lesssim x_j^{1/2+\sigma}$, the cap can be chosen of order $(2+t)^{2\eta}(\log t)^2$. When $g^3=c_0/\tau$, the exponent $2\eta$ is replaced by $4\eta/3$. In the general case the sufficient comparisons are $1/2+2\eta<5/6$ and $2\eta+\sigma<5/6$. In particular no lower bound for $\eta$ or $\sigma$ is needed. The bound just proved for the left-hand side of~\eqref{eq:common-gravity-weighted} is $C x_i^{2\eta+\sigma}\ell_i^m$ (or $C x_i^{4\eta/3+\sigma}\ell_i^m$ for the stated choice of $g$). These powers are derived from the exact factors and the incoming velocity, not used to select the Gevrey radius or the cutoff.

\paragraph{Positivity of heights in the original reference.}
The bound with the absolute amplification also retains the original sign condition, on a reached prefix with the provisional ridge, radial and polynomial order-two bounds. Indeed, up to a first possible zero of a height, all dominant brackets are at most one. By the factorization in~\autoref{lem:subdom-brack} and ridge separation, the absolute Hamiltonian error is rapidly decreasing in $2+t$. The constraint~\eqref{Hdom} therefore gives $2\Ucal_{\dom}\leq\vbtot^2+\Obig_N((2+t)^{-N})$ there. A wall attaining zero must be an active wall, since the inactive heights have the strict separation. Its original coefficient has modulus at least $e^{-\hstop}/M_{\rm g}$, up to a fixed factor, by the transformed active lower bound. Consequently at such a point
\be
 W_A\lesssim M_{\rm g}(t)^2 e^{2\hstop(t)}
       \big(\vbtot^2+\Obig_N((2+t)^{-N})\big)=o_L(1).
\ee
For the equality use the radial upper velocity estimate $\vbtot\lesssim(2+t)^{-1/2}(\log t)^m$ on the reached prefix (the calculation of~\eqref{eq:velocity-change-block}), and the first rate comparison in~\autoref{prop:common-gravity-entrances}. This contradicts $W_A=1$. The argument precedes the first contact and also applies inside an unfinished passage. It does not assert persistence of the transformed coefficient or of the other geometric margins beyond the reached prefix.

\phantomsection\label{rates:use:15490}

\paragraph{The cost of a gravitational passage up to the observation.}
The original height condition limits the effect of dividing by a small gravitational coefficient. Write $x_i=2+l_i$, $\ell_i=\log l_i$ and take $U_i$ as in~\autoref{lem:transport-normal-speed}. Set
\bel{eq:restoration-running-cost}
 \mathfrak m(v)=\max\bigl(\{1\}\cup
 \{\min(\kappa_i,U_i^{-1}): A_i=1,\ l_i\leq v\}\bigr)
 \lesssim (2+v)^{1/2}(\log v)^{3\beta/2}.
\ee
The maximum runs over admitted entrances only. Here $\kappa_i$ is relative to the initial reference, with value one in that reference. At a rejected entrance we keep the left value of $\mathfrak m$ and do not assign a new diagonal. The bound follows from~\eqref{eq:three-log-speed}.

\begin{lemma}[The gravitational wall integral before and after the turn]\label{lem:restoration-turn-cost}
Use the free estimates, polynomial inverse bounds and incoming test of~\autoref{cor:common-frame-restarts} on a provisional interval with nonnegative original heights. In the discarded terms a fixed polynomial bound on the shifted norms suffices. For $A_i=1$, let $v$ be any observation on the passage and put $\theta_i=\lambda_i(v,x_*)$. Then
\bse
\bel{eq:restoration-turn-factor}
 \frac{\theta_i}{|C_i(x_*)|}
 \lesssim \min(\kappa_i\ell_i,U_i^{-1}),
 \qquad
 \|I_i(v)\|\lesssim \mathfrak m(v)\ell_i U_i .
\ee
For $i$ the last entrance reached by $v$, possibly followed by a free interval, one has
\bel{eq:restoration-gravity-sums}
 \begin{aligned}
 \frac{A_{\rm g}(v)}{\mathfrak m(v)}
 &\lesssim \sum_{j\leq i}\ell_j U_j=o_L(1),\\
 \frac{B_{\rm g}(v)}{\mathfrak m(v)}
 &\lesssim \sqrt{x_i}\ell_i^m+
  \ell_i\sum_{j\leq i}(U_i+U_j)\Lambda_{j,1}
 =o_L(\Xi_{\vS}(v))
 \end{aligned}
\ee
\ese
for a fixed $m$. The norms are taken in the original reference at the observation radius.
\end{lemma}
\begin{proof}
\noindent{\bf 1.} \emph{The normal energy at the center.}
Write $u=w_{A_i}\cdot\vb$, $C_*=C_i(x_*)$. By~\eqref{eq:local-normal-speed-amplitude} and the single-wall estimates through $v$, $\mu\asymp U_i$ and $|C_{A_i}|\asymp |C_*|$ at the center. Indeed the increments of $\mu^2$ and $C_{A_i}$, the entrance potential and the spatial oscillations are rapidly decreasing, while $U_i^{-1},|C_*|^{-1}$ are polynomially bounded. If $u$ has reached zero, evaluate $\mu=2|C_{A_i}|\sqrt{W_{A_i}}$ at that time. Since $W_{A_i}\leq1$, this gives $|C_*|\gtrsim U_i$. Otherwise $u<0$ and at $v$ we have
\be
 \frac{1+\tanh X}{2}
 =\frac{2C_{A_i}^2 W_{A_i}}{\mu(\mu-u)}
 \lesssim \min\bigl(1,|C_*|^2/U_i^2\bigr)
 \leq |C_*|/U_i .
\ee
Replacing $X$ by the phase in~\eqref{eq:partial-frozen-integral} costs a rapidly decreasing error, even after division by $|C_*|$. This proves the first inequality in~\eqref{eq:restoration-turn-factor} since $|C_*|^{-1}\lesssim\kappa_i\ell_i$ also holds. At a reflected exit the estimate holds with $1$ in place of $\theta_i$.

\vskip.2cm
\noindent{\bf 2.} \emph{One derivative at the observation.}
The proof of~\eqref{eq:log-center-comparison} gives $\|C_i^{-1}\|\lesssim |C_*|^{-1}$. On the ball the positive-order sum and oscillation of the phase are small. Indeed one separates a derivative at $z(l_i)$ in each of $\log|C_i|$, $\log(-u_i)$ and the incoming height, and uses $v-l_i\lesssim x_i\ell_i^{3\beta}$ from~\autoref{cor:smaller-cutoff-energy} for the linear time term. Consequently $\|\lambda_i\|+\|\lambda_i(1-\lambda_i)\|\lesssim\theta_i$ by the exponential expansion following~\eqref{eq:observed-impulse}. This gives the second bound in~\eqref{eq:restoration-turn-factor}. Differentiating the frozen primitive by~\eqref{eq:three-stop-identity}, we obtain, up to rapidly decreasing errors,
\be
 \|\ehat I_i(v)\|\lesssim
 \frac{\theta_i}{|C_*|}
 \bigl(\|\ehat u_i\|+U_i\Lambda_{i,1}
       +U_i\|\ehat z_i^{\rm in}\|+U_i(v-l_i)\|\ehat u_i\|\bigr).
\ee
The last term in parentheses is $O(\sqrt{x_i}\ell_i^m)$ by the free velocity bound and the upper bound on $U_i$. Use~\eqref{eq:observed-speed-phase} for the preceding term. Its displacement sum uses logarithmic derivatives, unchanged by the constant diagonal at each earlier entrance. The polynomial inverse bound suffices for the errors in the single-wall identities. At every earlier completed gravitational passage $j$ the last two terms drop out up to rapidly decreasing errors, since $1-\lambda_j(r_j)$ is rapidly decreasing. Thus one uses the phase estimate only once.

\vskip.2cm
\noindent{\bf 3.} \emph{Summation.}
Divide by the running maximum, using $\mathfrak m(l_j)\leq\mathfrak m(v)$. The logarithmic count absorbs the terms $\ell_j\|\ehat u_j\|$ into a fixed power of $\ell_i$. The remaining terms give~\eqref{eq:restoration-gravity-sums} by~\eqref{eq:observed-speed-profile} and~\eqref{eq:log-center-comparison}. For the first sum use $U_j\lesssim x_j^{-1/2}(\log x_j)^m$ and sum on dyadic blocks beginning at $2+t_0$. The rapidly decreasing errors are summable by the same count.
\end{proof}

\paragraph{Propagation of the energy through successive restorations.}
The stronger bound~\eqref{eq:common-gravitational-test} is useful for retaining the original shear amplitude. For continuation we can allow the loss in~\eqref{eq:restoration-running-cost} on the shear alone.

\begin{proposition}[Continuation with an enlarged shear bound in the original reference]\label{prop:energy-through-restorations}
Take the prepared data, geometry, logarithmic thickness with $\beta>2$ and frozen cutoff specified in the dimension $3$ assertion of~\autoref{thm:rolling-existence-conditional}. Continue while the geometric margins hold and each entrance satisfies~\eqref{eq:observed-speed-profile}. The estimates~\eqref{std-rolling-high}, the two frame bounds and~\eqref{std-rolling-en} hold up to this stopping rule, with no provisional derivative or energy estimate among the data.

For the restorations~\eqref{eq:common-positive-diagonal} with absolute factors $k,g\geq1$, the only change in~\eqref{std-rolling-high} is the shear amplitude
\bel{eq:restoration-shear-only}
 \|\vS(t)\|_{G^\infty_{s,z(t)|K-1}}\leq\mathfrak m(t)\Xi_{\vS}(t),
 \qquad
 \|\vT(t)\|_{G^\infty_{s,z(t)|K-1}}\leq\Xi_{\vS}(t).
\ee
The heights, ridge separation, compression, times, balls and derivative weights are those of the original reference. On each free interval use the original wall alternative or restore the three margins at the preceding cut as in~\autoref{prop:rescaled-free-margin}. The thresholds $\tau_A$ for the three components are the prescribed strict multiples of $e^{-\hstop}$ at the cut. The active margin then persists on the observed passage, as shown below. In both cases the estimates include any last observed portion of a bounce and the fixed-order variation bound~\eqref{eq:three-logarithmic-variation} for the data of~\autoref{prop:three-uniform-variation} below. At the first entrance where~\eqref{eq:observed-speed-profile} no longer holds, they give only the left trace.
\end{proposition}

\begin{proof}
\noindent{\bf 1.} \emph{The initial margins and the reference.}
Fix a finite observation interval. Use the constants and the order of choices in Steps~{\bf 1} and~{\bf 2} of~\autoref{thm:cusp-closure} below for the energy at $z(t)=(2+t)^{-D_0}$, with $p>4$ and $p'>p+(m_{\rm Sob}+5)(s+D_0)+1$ in~\eqref{eq:velocity-shifts}. Apply the fixed enlargement there to the pointwise bounds, using~\eqref{eq:restoration-shear-only} and retaining the two frame bounds. Use the reduced first line of~\eqref{eq:velocity-shifts}, so that among the first derivatives of shear and torsion only the active derivative is tested, and only during its passage. These finitely many bounds start strictly. Indeed $\vbtot(t_0)\lesssim L^{-1}$ by the bound on $Y$ and compactness of $\va(t_0)/L$ in the timelike chamber. Each fixed initial shift at $e^\sigma z(t_0)<R_0/2$ costs at most $CL$, and the positive orders of $\va$ cost $O(L e^\sigma z(t_0))$. The initial frame bound has fixed slack. With $O(t_0)=\Id$ and $u_{ij},v_{ij}\leq1$ in~\eqref{eq:direct-array}, the initial auxiliary energy is polynomial in $2+t_0$, uniformly in its truncation.

Keep $E,V_{ij}$ and $h(t)=\int_{t_0}^t\sup_{\Mcal_v}\vbtot(v)\,dv$ from the initial slice. Since $e^{\widetilde{\va}^i}\widetilde{\ve}_i=e^{\va^i}\ve_i$ and $\widetilde{\vatot}=\vatot$, the physical orthonormal frame and its rotation $O$ are unchanged. Undo the diagonal change of components before forming $Z$ in~\eqref{eq:direct-array}, in particular $x_i^j=d_j\widetilde x_i^j$. Then $d_I^{-1}\widetilde{\ehat}_I Z=\ehat_I Z$ and both energy traces agree by~\autoref{prop:diag-covariant-rolling}. This computation involves no derivative in time of a chosen diagonal.

\vskip.2cm
\noindent{\bf 2.} \emph{The order-zero energy coefficient.}
Proceed from one entrance to the next. On the first free interval $\mathfrak m=1$. At every later free trace use only the factors already admitted. By~\eqref{eq:restoration-running-cost} for those factors,
$\mathfrak m(t)\Xi_{\vS}(t)\lesssim(2+t)^{4/3}(\log t)^{3\beta/2}$.
Thus all order-two bounds on the provisional interval cost fixed polynomials. For a restoration of all three margins at a cut $l$ this already bounds the absolute diagonal factors. Indeed the left trace gives
\be
 \kappa\leq (|S|/\tau_2)^{4/3}(|Q|/\tau_3)^{2/3}
 \lesssim (2+l)^{8/3}(\log l)^{3\beta+2}
\ee
by~\eqref{eq:common-positive-feasible} and $\tau_A^{-1}\lesssim\log l$. This uses the old shear bound before choosing the new diagonal. By~\autoref{prop:rescaled-free-margin} the strict margins persist through the free flight. In the original alternative, ridge separation ensures that the wall of least height has the coefficient bound. In particular at the next free trace $l_i$, this wall is $A_i$. In either case its original coefficient has polynomially bounded inverse there.

On the bounce $\del_t C_{A_i}$ contains only discarded terms. By the provisional order-two bounds, the original height signs and~\autoref{lem:rolling-wall-separation}, its absolute value is $O_M((2+t)^{-M})$ for each fixed $M$, without division by $C_{A_i}$. Integrating from $l_i$, even with the scalar factor of the preceding free reference, gives a rapidly decreasing increment. Since $e^{-\hstop}$ is nonincreasing, the incoming margin persists with a fixed smaller slack. In particular no new lower bound is required during the passage. We may use the preceding free diagonal for the active wall, or any smaller amplification already giving its strict entrance margin.

The wall of least original height therefore has a polynomial inverse bound at every time. Hence $\max_A W_A\lesssim (2+t)^m\Ucal_{\dom}$ for a fixed $m$. In~\autoref{lem:squeezing-acceptable} the other bracket of each error product supplies $e^{-2\hsub}$. The relative error is rapidly decreasing, so that
\be
 |C_A|e^{-w_A\cdot\va}\leq\sqrt{\Ucal_{\dom}}\lesssim\vbtot .
\ee
In particular the enlarged unweighted shear does not enter the coefficient of $\sup_{\Mcal_t}\vbtot$ in~\eqref{eq:five-row}. The proof of~\autoref{prop:strict-compression} uses the frame bounds and the same small errors. As in~\autoref{subsec:three-quadratic}, it gives $\rho^2\asymp 2+t$ and $\vatot\gtrsim\sqrt{2+t}$. The estimates of~\autoref{lem:position-growth}, \autoref{cor:uniform-entry} and~\eqref{eq:three-frozen-cutoff-range} now apply. The proofs use the forces $C_A^2W_A$, the rapidly decreasing errors and the original heights. These estimates apply first up to $l_i$ with the old maximum. Only after~\eqref{eq:three-log-speed} is established there do we include $\min(\kappa_i,U_i^{-1})$ for an admitted gravitational entrance. This proves~\eqref{eq:restoration-running-cost} for the next interval.

\vskip.2cm
\noindent{\bf 3.} \emph{Energy up to a first contact.}
First work within the provisional bounds of Step~{\bf 1}. On a fixed prefix take $N'\geq\sup K+m_{\rm Sob}+6$ and use $W_j=(e^\sigma z)^j/(j!)^s$. Up to first contact with $\widetilde E_{N'}=e^{\mu_0 K}$ take
$0<\mu_0<\gamma_{\rm en}(s-1)<\sigma<(s-1)\log4$.
For the active coefficient the provisional first shift gives a positive sum at most $Cz(2+t)^p$. The exponential of the height has the same relative bound on its positive orders. For every omitted shear or torsion component~\eqref{eq:inactive-first-shift} absorbs the larger polynomial cost. Thus the estimate on $\ehat Z$ in Step~{\bf 1} of~\autoref{prop:velocity-input} applies. In particular the second derivatives of $O,M,\va$ carry the small spatial weights. The last blocks of $Z$ at total order $K-1$ are supplied by the provisional integral bound with the gain $e^{-(\sigma-\mu_0)K}$ up to polynomial and volume factors. We obtain
\be
 \sum_{j=0}^{K-2}[\ehat Z]_{j,z}\lesssim(2+t)^{p_1},\qquad
 \sum_{j=1}^{K-1}[Z]_{j,z}\lesssim z(2+t)^{p_1}
\ee
with $p_1$ independent of $d,D_0$. As there, choose $d>p_1+3$ and then $D_0>p_1+p_0+3$ sufficiently large. Step~{\bf 4} of~\autoref{prop:five-energy} absorbs the lower differentiated factors by these two bounds and the higher ones by the gain $e^{-(\gamma_{\rm en}(s-1)-\mu_0)K}$. At an increase of $K$, the left integral trace supplies the new orders of $O$ at exponentially small cost in $K_-$. These costs are summable over the distinct old integers. Integration with the same initial value across every change of reference gives
\bel{eq:restoration-auxiliary-energy}
 \widetilde E_{N'}(t)\lesssim (2+t)^{m_1}\exp(C_{\rm tr}h(t)).
\ee

To see the uniformity in the number of restorations, divide the differential inequality on each piece by the same integrating factor $(2+t)^{m_1}\exp(C_{\rm tr}h(t))$, starting at $t_0$. The endpoint terms at a restoration cancel by Step~{\bf 1}. At cutoff increases the normalized errors are bounded in sum by $C\sum_{d\geq K(t_0)}e^{-cd}$, since each old integer occurs at most once as the lower endpoint of a strict increase. In particular the constant in~\eqref{eq:restoration-auxiliary-energy} is incurred only once.

This excludes contact since $L+h+\log t+\log^+(1/r)=o(K)$, including at the old cutoff. There is no change of the energy weights at a jump of $K$. With the reconstruction of Step~{\bf 2} of~\autoref{prop:velocity-input}, the logarithm of the cost at total order $j+\nu\geq K$, for a fixed shift $\nu$, is bounded above by
\be
 C_\nu\bigl(L+h+\log^+(1/r)+\log t+\log(1+j)\bigr)-\sigma j .
\ee

For fixed $\nu$, absorb $C_\nu\log(1+j)$ into $\sigma j/4+O_\nu(1)$. The other positive terms are $o(K)$ uniformly on the prefix. Since $j\geq K-\nu$, summation in $j$ costs at most $C_\nu' e^{-\sigma K/2}$, independently of the upper truncation. At an increase use $K_-$ throughout this argument.
Here $\log\max V_{ij}\lesssim L$ occurs once. For each partial sum take $N'$ above its last order and all reconstruction and Sobolev shifts. Since the provisional pointwise tests are finite and independent of $N'$, monotone convergence now gives~\eqref{eq:three-frozen-energy-tail} for every fixed shift. Thus the discarded sources, also after the fixed differentiations in the transfer formulas, are rapidly decreasing in the full norm. Recover the five terms of~\eqref{eq:rolling-Gevrey-energy-correct} at $R_2\leq z$ as in Step~{\bf 2} of~\autoref{thm:cusp-closure} below. The unweighted factors and their fixed shifts cost only a polynomial, the homogeneous sums of the exponents are small and the exponential weights cost at most $e^{2a_*}$. This yields~\eqref{std-rolling-en} since $\Cen>2$ and $a_*\gtrsim\sqrt{2+t}$.

For clarity, the limit in the truncation can be taken on the interval defined by the finite pointwise bounds alone. For any compact subinterval choose $N'$ larger than all the cutoffs there and the required shifts. If the auxiliary integral bound first became an equality for this $N'$, the estimate~\eqref{eq:restoration-auxiliary-energy} through that time would contradict equality, with the old cutoff at a jump. This argument is separate for each $N'$ and uses only the low orders and the provisional integral bound at that same $N'$. Hence there is no infimum of contact times over an infinite set of orders to be attained. The pointwise improvements obtained after summation extend to the endpoint by the same uniform bounds.

\vskip.2cm
\noindent{\bf 4.} \emph{Starting and improving the active derivative.}
Up to a new entrance $l_i$, Step~{\bf 3} uses the active derivatives on earlier passages only. In particular it applies through the free trace at $l_i$. At an entrance passing the incoming test, the diagonal summand in~\eqref{eq:observed-speed-profile} and~\eqref{eq:three-log-speed} give
\be
 \Lambda_{i,*}\lesssim \frac{\Xi_{\vS}(l_i)}{\ell_i U_i}
 \lesssim x_i^{4/3}\ell_i^{3\beta/2-1}=o(x_i^{3/2}).
\ee
In the proof of~\autoref{lem:last-window} all selected portions prior to this entrance have polynomial inverses. Choose the accuracy in~\eqref{eq:log-center-sum} once for these polynomial costs, as in~\autoref{cor:common-frame-restarts}. In the interpolation there the required power $P$ is fixed from the order-zero and inverse bounds before choosing $D_0$. The finitely many interpolation losses then affect only $C_N$ in $J_i^*$. This constant is fixed before $L$ and is used unchanged in Parts~\ref{part:3} and~\ref{part:4}. Hence~\eqref{eq:log-center-comparison} applies before any use of the active derivative on the new passage. The comparison extends to the full norm by the tail of Step~{\bf 3} for $C_i$ and the geometric series for $C_i(x_*)/C_i$. In particular the error in replacing $\Lambda_{i,*}$ by the full first derivative norm in~\eqref{eq:observed-speed-profile} is $o_L(1)$ after normalization and summation.

More explicitly, normalize $C_i$ by its value at $x_*$. Choose the accuracy in the absolute tail estimate higher than the polynomial inverse cost by $M+2$ powers of $x_i$. The normalized first derivative then has norm at most $(1+o_L(1))\Lambda_{i,*}+O_M(x_i^{-M-2})$ by the exponential expansion at the center. Extracting one derivative gives a positive-order sum $O(z(l_i)\Lambda_{i,*})+O_M(x_i^{-M-2})$ for the normalized coefficient itself. Its order-zero oscillation is rapidly decreasing by the ball radius. The geometric series therefore costs $1+o_L(1)$ uniformly in $i$. For $M>0$ the additive errors in the inner sum are bounded by
\be
 C_M\sum_{d\geq\lfloor\log_2(2+t_0)\rfloor}
 (1+d)^{1+\beta/2}2^{-d(M+2)},
\ee
using the count up to the end of each dyadic interval and the uniform upper bound for $U_i+U_j$. This tends to zero even before multiplication by the bounded factor $\ell_i/\Xi_{\vS}(l_i)$.

The exponential product rule, or Step~{\bf 2} of~\autoref{cor:log-center-test} before division, gives
\bel{eq:restoration-active-start}
 \|\ehat C_i\|_{G^\infty_{s,z(l_i)|K_i-2}}
 \lesssim (1+\mathfrak m(l_i)\Xi_{\vS}(l_i))x_i^{3/2}
 \lesssim x_i^{17/6}\ell_i^{3\beta/2}=o_L(x_i^p).
\ee
This starts the active test strictly. Up to any first contact on the new passage, Step~{\bf 3} applies with that provisional test. Every term of $\del_t C_{A_i}$ is discarded. Its first derivative uses at most three shifts, bounded polynomially below the cutoff and by the recovered tail above it. Integration over the observed portion gives a rapidly decreasing increment in the first derivative norm at the observation radius. Thus~\eqref{eq:restoration-active-start} improves the active test up to that observation. No estimate to the right of an entrance where~\eqref{eq:observed-speed-profile} is violated is used.

\vskip.2cm
\noindent{\bf 5.} \emph{The other components and the changes of cutoff.}
The free estimate~\eqref{eq:velocity-free-input} follows from Steps~{\bf 3} and~{\bf 4} of~\autoref{prop:velocity-input}. The defects are rapidly decreasing at insertion, and every new order is supplied by the old tail. The displacement at a completed exit uses $\log |C_j|$ and its first derivative as in~\eqref{eq:observed-speed-phase}. Polynomial bounds on the inverse suffice there since the undifferentiated logarithm costs $O(\ell_j)$ and the differentiated term is already in the entrance sum. In using~\autoref{cor:common-frame-restarts} and~\autoref{lem:restoration-turn-cost}, the polynomial provisional bounds may be those with the enlarged shear. Indeed Steps~{\bf 2}--{\bf 4} give all the transfer errors and entrance comparisons used there. The symmetry integrals require only polynomial bounds on the shear in the discarded terms, and the original inverse symmetry coefficients still cost at most $C\ell_j$. Hence~\eqref{eq:common-symmetry-first} and~\eqref{eq:restoration-gravity-sums} apply. By~\eqref{eq:common-shear-propagation} we have
\be
 \frac{\|\vS(v)\|}{\mathfrak m(v)}
 \lesssim 1+\frac{B_{\rm g}(v)}{\mathfrak m(v)}
   +\frac{A_{\rm g}(v)}{\mathfrak m(v)}(1+B_{\rm s}(v))
 =o_L(\Xi_{\vS}(v)).
\ee
The torsion and the first derivatives of both frame matrices are $o_L(\Xi_{\vS}(v))$ by~\eqref{eq:common-frame-propagation}--\eqref{eq:common-torsion-propagation}, and the matrices change by $o_L(1)$. Before the first entrance the same conclusions follow by integrating the free equations.

For the velocity, differentiate the product $C_i I_i(v)=-u_i\lambda_i(v)$ up to rapidly decreasing errors. The factor $1/C_i$ has disappeared. By Step~{\bf 2} of~\autoref{lem:restoration-turn-cost} and~\eqref{eq:observed-speed-phase}, on any current passage
\be
 \|\ehat(C_i I_i(v))\|\lesssim
 \sqrt{x_i}\ell_i^m+\sum_{j\leq i}(U_i+U_j)\Lambda_{j,1}.
\ee
Thus~\eqref{eq:upper-primitive} gives $\|\ehat\vb(v)\|\lesssim 1+\Xi_{\vS}(v)$, and one time integration gives $\|\ehat\va(v)\|\lesssim(2+v)^{11/6}$. This improves the reduced first line of~\eqref{eq:velocity-shifts}. Separating one derivative gains $z$ for the positive orders of $\va,\vb,P,P^{-1}$. The undifferentiated exponents and velocities have the strict margins of Step~{\bf 2} by $\rho^2\asymp 2+t$, the logarithmic position bound and $Y<2$. The remaining shifts through the admitted orders cost at most $K^s/z$ each, giving strict improvement with the chosen $p'$.

At a jump of $\mathfrak m$ the old bound is stronger. At a jump of $K$, the first new total order is $K_-$ for $\vS,\vT,\vb$ and $K_-+1$ for $\va,P,P^{-1}$. The whole increment is exponentially small by the left trace in Step~{\bf 3}, including the required shifts. At a new active entrance Step~{\bf 4} starts the additional test. Hence none of the provisional estimates can be the first to fail. At every finite endpoint with the stated domain margins, the bounds through order two imply~\eqref{eq:finite-geometric-test}. If an entrance fails the incoming test, only the preceding estimates and the free trace have been used.

Finally keep the diagonal fixed under variation. The proof of~\autoref{prop:three-uniform-variation} below uses the order-zero weighted coefficients and polynomial reference bounds just obtained. Each passage still costs at most a fixed power of $2+t$ for any fixed order. With $\qnum(t)\lesssim(\log t)^{1+\beta/2}$ this gives~\eqref{eq:three-logarithmic-variation}, including a last incomplete passage. This estimate does not differentiate the rule for choosing the reference.
\end{proof}
\phantomsection\label{rates:use:15650}

\paragraph{The incoming test in the original reference.}
With the accuracy and radius of~\eqref{eq:log-center-sum}, put $B_i=C_N(1+y_i)\ell_i$, so that $J_i^*=\lceil B_i\rceil$ and $z_i=z(l_i)$. Put $\psi(x)=\max(0,\min(x,1))$. At the observed entrance evaluate the spatial derivatives at $x_*$ with the time and wall label fixed. Define
\bel{eq:three-mark-list}
 \Lambda_i^+=\max_l\sum_{d\geq0}\psi(B_i+2-d)
 \frac{z_i^d}{(d!)^s}
 \Bigl(\sum_{|I|=d}|\ehat_I\ehat_l\log|C_i||^2\Bigr)^{1/2},
 \qquad z_i=z(l_i).
\ee
Use the same $z_i=z(l_i)$ and the same $J_i^*$ in~\eqref{eq:log-center-sum} and~\eqref{eq:three-mark-list}. The latter sum includes each of the former terms with weight one. In a restored reference divide each derivative of word $Il$ by $d_Id_l$ as in~\autoref{prop:diag-covariant-rolling}. For the entrances passed with $\Lambda_j^+\leq 2x_j^\nu$, $1<\nu<4/3$, we get
\bel{eq:restoration-weak-mark}
 \frac{\ell_i}{\Xi_{\vS}(l_i)}
 \sum_{j\leq i}(U_i+U_j)\Lambda_{j,*}
 \lesssim \ell_i^{2+\beta/2} x_i^{\nu-4/3}=o_L(1).
\ee
Indeed at the entrance $|w_{A_i}\cdot\va^{\text{unit}}|=\hsub(l_i)/(3\rho)=O(x_i^{-1/3})$ at $x_*$. In the Lorentz frame of $\va^{\text{unit}}$ the time component of $\vb$ is $Y/\rho$ and its spatial length is at most $Y/\rho$ by causality. Thus $U_i\lesssim x_i^{-1/2}$ by spatial fluctuation, and $U_i+U_j\lesssim x_j^{-1/2}$ for $j\leq i$. This proves the required smallness uniformly from the first entrance. No estimate for $\Gamma_j$ enters the energy argument. Under the original coefficient margins $\mathfrak m=1$ throughout. For restored margins with $k,g\geq1$ the estimate with $\mathfrak m$ suffices for continuation, even when the sharper bound of~\autoref{prop:common-gravity-entrances} is unavailable.

\paragraph{When the absolute factor $k$ falls below one.}
After several changes the absolute factor may be smaller than one even if the last relative factor is larger. Then $|C_2|^{-1}$ can cost $k^{-3}\log t$ and the preceding proof of~\eqref{eq:common-symmetry-first} needs a separate estimate. We give one in terms of quantities already observed. At each free cut use the two margins $k^4g^2|T|\geq\tau_1$ and $k^{-3}|S|\geq\tau_2$ with the notation of~\eqref{eq:common-positive-feasible}, retaining the third margin. Consider the choices $g=1$ or $g^3=c_0/\tau_3\geq1$ above. For the diagonal used from the free cut preceding entrance $i$ put
\bel{eq:restoration-backward-size}
 J_i=\max(1,\max_{j\leq i} k_j^{-3}),\qquad
 H_i^\circ=1+\max_{j\leq i} U_j\Lambda_{j,*},\qquad J_0=H_0^\circ=1 .
\ee
Here $J_i$ measures the cost at wall $2$, independently of the order $J_i^*$ in~\eqref{eq:log-center-sum}. If $A_{\rm s}\leq1$ at the earlier free cuts, we claim
\bel{eq:restoration-backward}
 J_i\lesssim\ell_i^m (H_{i-1}^\circ)^3,\qquad
 B_{\rm s}(v)\lesssim \ell_i^m J_i\big(\sqrt{x_i}+H_i^\circ\big)
\ee
for a fixed $m$, with $i$ the last admitted entrance at $v$.

Indeed at the cut preceding $j$ the first margin gives $k_j^{-3}\leq(g_j^2|T|/\tau_1)^{3/4}$. The cut is free, so every earlier symmetry integral is complete. Its differentiated norm costs at most $C\ell_j^m J_{j-1}H_{j-1}^\circ$ by the quotient rule applied to $-u_h/C_h$ for $h<j$, using~\eqref{eq:log-center-comparison} and~\eqref{eq:velocity-free-input}. Thus~\eqref{eq:common-torsion-propagation} and the count give
\be
 |T|\lesssim \ell_j^m J_{j-1}H_{j-1}^\circ,\qquad
 J_i\lesssim \ell_i^m (J_i H_{i-1}^\circ)^{3/4}.
\ee
Taking the fourth power after division by $J_i^{3/4}$ proves the first inequality of~\eqref{eq:restoration-backward}. This argument uses only the left trace. In particular the polynomial bounds on the inverse factors needed before the incoming test follow already from the provisional polynomial bound on $T$ at the cut. For a partial symmetry integral the estimate in Step~{\bf 2} of~\autoref{lem:restoration-turn-cost} applies with $\theta_i/|C_i(x_*)|\lesssim\ell_i J_i$. Since $U_i/U_j\lesssim\ell_i^{3\beta/2}$ for $j\leq i$, the phase sum costs at most $C\ell_i^m H_i^\circ$. This proves the second bound.

On prefixes starting at the initial cut for which the stronger estimate $\Lambda_j^+\lesssim x_j^{1/2+\epsilon}$ is available uniformly, these inequalities give
\bel{eq:restoration-backward-rates}
 A_{\rm s}(v)\lesssim\sum_{j\leq i} x_j^{-1/2+3\epsilon}\ell_j^m,\qquad
 B_{\rm s}(v)\lesssim\ell_i^m\big(x_i^{1/2+3\epsilon}+x_i^{4\epsilon}\big).
\ee
Indeed $H_i^\circ\lesssim x_i^\epsilon$, and $\|I_j\|\lesssim J_j\ell_j U_j$ at each symmetry wall. For $0<\epsilon<1/9$ the first sum is $o_L(1)$ by dyadic summation, and the second bound is $o_L(\Xi_{\vS}(v))$. Thus the proof of~\autoref{prop:energy-through-restorations} still applies with only the shear enlarged. Indeed the first bound of~\eqref{eq:restoration-backward-rates} uses $A_{\rm s}\leq1$ only at the preceding cuts. Starting with the empty sum, it gives $A_{\rm s}<1$ through the current passage and at the next free cut by induction. The gravitational estimate uses only the gravitational inverse and is unchanged. For $k_i<1$ and $\kappa_i<1$, the maximum in~\eqref{eq:restoration-running-cost} is still at least one.

\phantomsection\label{rates:use:15701}

\begin{corollary}[Continuation for arbitrary positive diagonal factors]\label{cor:both-diagonal}
In the setting of~\autoref{prop:energy-through-restorations} allow arbitrary positive absolute factors in~\eqref{eq:common-positive-diagonal} restoring the three margins at the free cuts. Keep the same incoming test~\eqref{eq:observed-speed-profile}, measured in the original reference. Up to the same stopping rule, with $x=2+t$ and some fixed $m$, one has
\bse
\bel{eq:both-diagonal-frame}
 \|(P,P^{-1})(t)\|_{G^\infty_{s,z|K}}
 \lesssim (1+\qnum(t))^2 ,
\ee
\bel{eq:both-diagonal-amplitudes}
 \|(\vS,\vT,\ehat P,\ehat P^{-1})(t)\|_{G^\infty_{s,z|K-1}}
 \lesssim x^{4/3}(\log t)^m .
\ee
\ese
The velocity and exponent bounds, the positive orders of the two frame bounds in~\eqref{std-rolling-high}, the energy estimate~\eqref{std-rolling-en} and finite continuation hold with the same cutoffs and radii. The first estimate does not assert convergence of the frame.
\end{corollary}
\begin{proof}
\noindent{\bf 1.} \emph{The cost of a passage.}
At a free cut the margins give
\be
 k^3\leq |S|/\tau_2,\qquad g^3\leq |Q|/\tau_3,\qquad
 k^4g^2\geq\tau_1/|T|.
\ee
Thus the preceding polynomial bounds control both factors and both inverses by fixed powers of time, including before the next test. No bound on a relative change is needed. Apply~\autoref{prop:rescaled-free-margin} and Step~{\bf 2} of~\autoref{prop:energy-through-restorations}. Here and below the choices of the polynomial exponents can be made without using any of the radii. For instance, the provisional bounds of Step~{\bf 2} are $O(x^{3/2})$, so $k^{-3}\lesssim(g^2|T|/\tau_1)^{3/4}$, $g^{-3}\lesssim(k^4|T|/\tau_1)^{3/2}$ and $k^4g^2\lesssim x^3(\log t)^2$. In bounding the original inverse one needs the upper bounds for $k^{-3},g^{-3},k^4g^2$ respectively at walls $2,3,1$. The largest upper bound before multiplication by $\tau_A^{-1}$ is $O(x^{21/4}(\log t)^{7/2})$. Fix $D_0$ and the accuracy in~\eqref{eq:log-center-sum} once for all three costs, in the order of Steps~{\bf 3} and~{\bf 4} of~\autoref{prop:energy-through-restorations}.

At every wall the proof of~\autoref{lem:restoration-turn-cost} up to the estimate $\theta_i/|C_i(x_*)|\lesssim U_i^{-1}$ uses just the scalar normal energy, the original height and the polynomial inverse. In particular $\|I_i(v_i)\|\lesssim1$, also if the turn has not yet been reached. Write $q=1+\qnum(t)$ and use~\eqref{eq:common-impulse-budgets}. At a completed exit differentiate $-u_j/C_j$ and at the last observation retain the phase terms as in~\eqref{eq:observed-speed-phase}. With $i$ the last admitted entrance this gives
\bel{eq:both-diagonal-integrals}
 \begin{aligned}
 A_{\rm s}+A_{\rm g}&\lesssim q,\\
 B_{\rm s}+B_{\rm g}
 &\lesssim \sqrt{x_i}\ell_i^{3\beta/2}
 \Big(\sqrt{x_i}\ell_i^{m_0}+\sum_{j\le i}(U_i+U_j)\Lambda_{j,1}\Big)
 \lesssim x^{4/3}(\log t)^{m_1}.
 \end{aligned}
\ee

In detail, for a completed reflection the turn has already occurred, so $|C_j(x_*)|^{-1}\lesssim U_j^{-1}$. Its differentiated primitive costs at most $C(U_j^{-1}\|\ehat u_j\|+\Lambda_{j,1})$ apart from the summable errors. For the last passage it is the ratio $\theta_i/|C_i(x_*)|$ which is bounded by $C/U_i$. Both phase factors in~\eqref{eq:three-stop-identity} retain $\theta_i$, as in Step~{\bf 2} of~\autoref{lem:restoration-turn-cost}. Thus the last phase costs at most $CU_i^{-1}(\sqrt{x_i}\ell_i^{m_0}+H_i)$, with $H_i$ as in the proof of~\autoref{prop:continuation-observed-speeds}. Finally $\sum_{j\leq i}\Lambda_{j,1}\leq H_i\max_{j\leq i}U_j^{-1}$. No lower bound of order $U_i$ on the coefficient of an unfinished passage has been used.
Indeed $U_j^{-1}\lesssim\sqrt{x_i}\ell_i^{3\beta/2}$ for $j\le i$, and the first term inside the parentheses includes the count times the free velocity derivative. The last inequality uses~\eqref{eq:log-center-comparison} and~\eqref{eq:observed-speed-profile}. Before the first entrance the sums vanish.

\vskip.2cm
\noindent{\bf 2.} \emph{The frame in the energy estimate.}
For clarity we verify the provisional estimates used in Step~{\bf 1}. Allow a bound $F(t)=(\log t)^{m_2}$, $m_2>2+\beta$, for both frame matrices at order zero, and $x^{4/3}(\log t)^{m_3}$ for the norms in~\eqref{eq:both-diagonal-amplitudes}, with $m_3$ chosen below. Keep the reduced shifts of~\eqref{eq:velocity-shifts}. In dimension $3$, $\va^1+\va^2$ is the sum of the first two heights. Thus for every $j$,

The order of choices here matters. For any fixed $m_3$, $x^{4/3}(\log t)^{m_3}=o(x^{3/2})$. Thus the inverse estimates in Step~{\bf 1} can use the exponent $3/2$ independently of $m_3$. The entrance derivative bound obtained by multiplying this provisional amplitude by $x_i^{3/2}$ is $O(x_i^3)$, still strictly below the allowance $x_i^p$. In particular the exponents used in recovering the energy do not require a prior choice of $m_3$.
\be
 e^{\va^j-\vatot}\leq e^{-\va^1-\va^2}
 \leq e^{-2\fsub(\vatot)/\vartheta}\leq e^{-2\hsub/\vartheta}.
\ee
Here $\vartheta<1$ is the fixed ridge margin in~\eqref{eq:rolling-strengthened}. Thus $F$ is absorbed in the speed bound for the prescribed balls even before improving compression. The compression calculation itself uses the frame only in exponentially small errors. The strong spatial separation and the polynomial inverse at the least height give the same relative Hamiltonian error.

In~\eqref{eq:direct-array} replace $M,M^{-1}$ by $M/F,M^{-1}/F$. These are two separately scaled unknowns, with product $F^{-2}\mathrm{Id}$. In taking spatial derivatives the scalar $F$ commutes with every field. Their equations are linear in the respective matrices with the additional dissipative coefficient $-F'/F$. Neither matrix occurs in the equations of the other blocks, where the coefficients of the spatial derivatives are represented by $x_i^l$ of~\eqref{eq:direct-array}. Thus~\eqref{eq:five-row} applies to the bounded rescaled matrices. In the reconstruction, undoing the two scalar divisions costs a fixed power of $F$ since the formulas have bounded degree and the spatial derivatives do not act on $F$. This changes only polynomial factors in Step~{\bf 3} of~\autoref{prop:energy-through-restorations}. At the next entrance the argument of Step~{\bf 4} gives $O(x_i^{17/6}\ell_i^{m_3})$ for the first active shift. As there, fix the accuracy of~\eqref{eq:log-center-sum} for the polynomial inverse costs before taking $L$ large. The reserved orders, the gain at the old cutoff and the integration of the active derivative are unchanged.

\vskip.2cm
\noindent{\bf 3.} \emph{Improvement.}
Keep the powers of $1+A_{\rm s}$ in the proof of~\autoref{prop:diag-common-propagation}. Put $B=B_{\rm s}+B_{\rm g}$. The frame products and their first derivatives cost at most $Cq^2$ and $Cq^2(1+B)$. The torsion products cost at most $Cq^4$ and the differentiated source uses at most $Cq^2 B$ by the frame bound. Finally the gravitational algebraic source costs at most $Cq$ times the torsion bound, followed by symmetry products of size at most $Cq$. Thus the second norm in the statement is bounded by $Cq^8(1+B)$, including the summable errors. These estimates also hold for a truncated product ending during a passage. Take $m_3>m_1+8(1+\beta/2)$ and use $q\lesssim(\log t)^{1+\beta/2}$. The exponents in~\eqref{eq:both-diagonal-integrals} come from the free velocity, count and phase bounds and are independent of $m_2,m_3$ since all discarded terms decay faster than every power. Both provisional bounds improve strictly. The positive orders of the two matrices gain $z$ upon separating one derivative. The velocity uses $C_i I_i$ as in Step~{\bf 5} of~\autoref{prop:energy-through-restorations}, independently of the size of the inverse. The argument at a change of cutoff and the endpoint criterion in that step finish the proof.

\par\noindent\emph{Fixed spatial orders under variation.}
The variation is taken in the original reference, with each admitted diagonal held fixed. The same prescribed function $F$ divides both auxiliary matrices. In the fixed-order argument of~\autoref{prop:three-uniform-variation} below all additional factors from~\eqref{eq:both-diagonal-frame}--\eqref{eq:both-diagonal-amplitudes} are polynomial in $2+t$ for each fixed order. They do not enter the principal energy coefficient. In particular, if the bound on each piece is $(2+t)^{C_k}$, the product including the cutoff changes counted in~\eqref{eq:three-variation-reached-sum} is bounded by
\be
 (2+t)^{C_k(1+\qnum(t)+\log t)}
 \leq \exp\bigl(C'_k(\log t)^{2+\beta/2}\bigr).
\ee
Here one uses $t\geq3$ and the logarithmic count. There is no factor per change of coordinates, since the two traces are compared in the original reference. This gives~\eqref{eq:three-fixed-order-statement} for the stated fixed variations. It gives no estimate for a derivative of the choice of restoration.
\end{proof}
\phantomsection\label{rates:use:15762}

\paragraph{The incoming derivatives in the initial reference.}
Use $\Lambda_i^+$ from~\eqref{eq:three-mark-list}. The last coefficient is observed before deciding whether to enter the passage. Write $r$ for the beginning of the preceding free flight, possibly $t_0$. With the time, the weights $z_i,B_i$ and the label $A_i$ fixed at their observed values, we have
\bel{eq:both-diagonal-log}
 \begin{aligned}
 (d_I d_l)^{-1}\widetilde{\ehat}_I\widetilde{\ehat}_l
       \log|\widetilde C_{A_i}|&=\ehat_I\ehat_l\log|C_{A_i}|,\\
 \Lambda_i^+&=\Lambda^+_{z_i,B_i}(C_{A_i}(r))+O_N((2+r)^{-N}).
 \end{aligned}
\ee
The first identity holds because the additive change in the logarithm is spatially constant. The notation on the second line means evaluation at $x_*$ with these same weights. Indeed $x_i\lesssim(2+r)(\log(2+r))^{3\beta}$ by~\eqref{eq:passage-size-ridge}. The required orders are bounded by a fixed power of $\ell_i$, below the old cutoff. During the free flight the equations used in~\eqref{eq:rescaled-free-defect} give a difference of the corresponding jets bounded by
\be
 \exp\big(-c(2+r)^{1/6}+C\ell_i^{m}\big).
\ee
Taking the logarithmic derivatives costs at most $\exp(C'\ell_i^{m'})$ by the polynomial inverse at the two ends and the product rule. No derivative of the choice of diagonal, of the time of entrance or of a cutoff occurs. These statements require the margin of the encountered wall at the free trace. They use no test on the incoming derivatives there.

\paragraph{Uniform recovery of the frame.}
Use the choices of $g$ preceding~\eqref{eq:restoration-backward-size}. On the interval of validity of~\autoref{cor:both-diagonal}, including every observed portion of the last admitted passage, the bound $\Lambda_j^+\le x_j^{1/2+\epsilon}$ with $0<\epsilon<1/9$ gives~\eqref{eq:restoration-shear-only} and uniform bounds for the frame and its inverse. In fact, for the pair of matrices in the original reference at the center, one has
\bel{eq:frame-recovery-tail}
 \sup_{v\ge l_i}
 \big|(P,P^{-1})(v)-(P,P^{-1})(l_i)\big|
 \lesssim x_i^{-1/2+3\epsilon}\ell_i^{m}
\ee
for some fixed $m$, with the supremum restricted to the admitted interval.

Indeed the expression inside the supremum in~\eqref{eq:observed-speed-profile} is $O(x_i^{\epsilon-5/6}\ell_i^{2+\beta/2})$. First use~\autoref{cor:both-diagonal}. To improve its bounds proceed by induction over the free cuts, starting with the empty sum. If $A_{\rm s}\le1$ at the preceding cuts, the estimate on $T$ there uses only completed symmetry passages. Thus~\eqref{eq:restoration-backward} gives $J_j\lesssim\ell_j^m x_j^{3\epsilon}$ before estimating the passage $j$. For any observed portion of that passage the scalar normal energy gives $\|I_j\|\lesssim \ell_j J_j U_j$ at either symmetry wall. The sum over $2^d x_i\le x_j<2^{d+1}x_i$ is bounded by
\be
 C(2^d x_i)^{-1/2+3\epsilon}(\ell_i+d)^{m'}
\ee
by the count. Summing from the first entrance gives $o_L(1)$ and closes the induction even when a cutoff changes. By~\eqref{eq:common-frame-propagation} both matrices are uniformly bounded. Summing instead from entrance $i$ and using~\eqref{Edom} and the inverse equation gives~\eqref{eq:frame-recovery-tail}, since the frame is constant to rapidly decreasing errors off the symmetry passages. Along an infinite admitted history the two limits are inverse to each other.

Finally~\eqref{eq:restoration-backward-rates} gives $B_{\rm s}=o_L(\Xi_{\vS})$, since $1/2+3\epsilon<5/6$ and $4\epsilon<5/6$. Apply~\eqref{eq:common-torsion-propagation} and then the gravitational estimate in Step~{\bf 5} of~\autoref{prop:energy-through-restorations}. This enlarges only the shear.

\paragraph{Choice of the second factor at a free cut.}
For a restoration on the whole ball, write $S_*,T_*,Q_*$ for the separate infima of $|S|,|T|,|Q|$ there. For positive infima the exact range of $g$ is
\bel{eq:restoration-g-range}
 \bigl(\tau_1/T_*\bigr)^{1/2}\bigl(\tau_2/S_*\bigr)^{2/3}
 \le g\le (Q_*/\tau_3)^{1/3}.
\ee
Indeed $k^3=S_*/\tau_2$ maximizes the restored torsion at fixed $g$. Substitution gives the lower endpoint, and the third margin gives the upper endpoint. Thus nonemptiness is precisely the product test in~\eqref{eq:common-positive-feasible} with the three infima. A zero infimum precludes restoration. We use the prescribed margins including their slack.

When the interval is nonempty, project $1$ onto it. This minimizes $\max(1,g^{-3},g^6)$, whose value is
\bel{eq:restoration-g-price}
 \max\Bigl(1,\frac{\tau_3}{Q_*},
     \bigl(\tau_1/T_*\bigr)^3\bigl(\tau_2/S_*\bigr)^4\Bigr).
\ee
No derivative acts on this choice. In particular a very large $Q_*$ does not require the use of the upper endpoint.

For any admissible choices put $G_i=\max_{j\le i}(1,g_j^{-3},g_j^6)$, taking unit factors when the original margins suffice. Under the same incoming derivative bound, now allowing arbitrary positive factors, replace $J_i$ in~\eqref{eq:restoration-backward-size} by the maximum of one and the costs $k_j^{-3}$ at wall $2$ and $g_j^{-3}$ at wall $3$ through rank $i$. While $A_{\rm s}\le1$ at the preceding cuts,
\bse
\bel{eq:restoration-g-recurrence}
 J_i\lesssim\max\bigl(G_i,\ell_i^m G_i^{1/4}(J_i H_{i-1}^\circ)^{3/4}\bigr)
 \lesssim \ell_i^{4m}G_i(H_{i-1}^\circ)^3 ,
\ee
\bel{eq:restoration-g-sums}
 A_{\rm s}(v)\lesssim\sum_{j\le i}G_j x_j^{-1/2+3\epsilon}\ell_j^{m'},
 \qquad B_{\rm s}(v)\lesssim G_i\ell_i^{m'}(x_i^{1/2+3\epsilon}+x_i^{4\epsilon}).
\ee
\ese
Indeed at wall $2$ the factor $g_j^{3/2}$ in the bound for $k_j^{-3}$ is at most $G_i^{1/4}$. At wall $3$ the cost is already bounded by $G_i$. Divide by $J_i^{3/4}$ when the second term controls the maximum. The proof of~\eqref{eq:restoration-backward-rates} then gives the two sums, since each symmetry integral uses only its own inverse. In particular the uniform recovery argument applies whenever $G_i$ grows at most as a fixed power of $\ell_i$, including Bruno's two choices. Feasibility alone gives no such estimate from~\eqref{eq:restoration-g-range}.

For $k<1$, continuation under~\eqref{eq:observed-speed-profile} allows the frame growth in~\eqref{eq:both-diagonal-frame}. Uniform bounds for both matrices require the stronger estimate on $\Lambda_j^+$ in this argument. To recover them we apply~\eqref{eq:restoration-backward-rates} starting at the first cut.

}

\Needspace{12\baselineskip}
\section{The rolling bootstrap in dimensions \texorpdfstring{$4\leq n\leq 9$}{4 to 9}}
\label{sec:closure-higher}

\subsection{Estimates from the incoming velocities during a wall passage}
\label{subsec:observed-impulses}

\paragraph{Reduction to the active coefficient at entry.} In dimensions $4\leq n\leq9$, we prove that the assumptions of~\autoref{thm:cusp-closure} below imply the continuation and stability criteria of~\autoref{sec:closure-common}. {We stop provisionally if any $|C_A|$ reaches half its initial lower bound $c_0$. Division by $C_A$ then costs at most $2/c_0$. The difficulty is to control the derivatives of $1/C_A$ as successive reflections change $C_A$.} If a bounce is still in progress, we bound the wall integral using only the data at entry (\autoref{prop:observed-fraction} below). For completed bounces, we add the contributions with their signs before estimating the sum (\autoref{prop:free-signed-test} below). By~\autoref{lem:projection-degree}, each term through which a spatial derivative affects a later active wall coefficient contains at least $n-3$ factors from intervening bounces. We use the smallness of these factors and the time between bounces to control the derivatives needed for both the solution and its first variation.

To test the first line of~\eqref{eq:velocity-shifts} on bootstrap intervals in~\autoref{prop:impulse-gradient}, suppose that for $m$ independent of $p,p',D_0$ and every entrance $l_i$, even on an unfinished bounce, we have
\bel{eq:entry-two-jets}
 \sum_{\nu=1}^2\ \sum_{0\leq j<J(l_i)}
 [\ehat^\nu C_{A_i}(l_i)]_{j,z(l_i)}\leq C(2+l_i)^m ,
\ee
then $H(t)\leq C'(2+t)^{m_1}$ for an exponent $m_1$ fixed independently of $p,p',D_0$. Here and below the constants are uniform in $c$ and the endpoint.

For any fixed number $g$ of groups as in~\autoref{prop:two-groups}, the estimate at an entrance is automatic if $g\leq2$ or $2+l_i\geq1/c$. At the other entrances with this splitting only $j<j_g$ with $j+\nu+g-1>m_{\rm Sob}+3$ need to be tested. If no splitting into two groups exists and $i$ ends the shortest prefix containing all walls $1,\ldots,n-1$, the suffix starting at $i$ must also contain all of them. Otherwise the prefix strictly before $i$ and this suffix would give such a splitting.

To prove the implication, we first recover the omitted orders in~\eqref{eq:entry-two-jets} by~\autoref{lem:last-window}. By~\eqref{eq:velocity-free-input} and~\eqref{eq:second-free-velocity}, both derivatives of the incoming velocity are already controlled. On a complete reflected passage we differentiate the quotient in~\autoref{prop:impulse-gradient} twice, using~\eqref{eq:second-free-defects}. This gives polynomial bounds for the first two derivatives of the completed integral with exponents depending only on $m$ and the fixed rates. In the frame equation~\eqref{eq:upper-transfer} the term containing spatial derivatives of the wall integral vanishes identically. Its differentiated algebraic part has a coefficient $\Obig(\ell_i|w_{A_i}\cdot\vb(l_i,x_*)|)$ on the incoming frame derivative after subtraction of the identity, where $\ell_i=\log l_i$. Thus~\eqref{eq:weighted-entrances} gives a polynomial bound for the first derivatives of the frozen fields.

For a partial integral we also need the incoming position. Twice differentiating the displacement formula of~\autoref{prop:single-wall-endpoints} at free times involves the first two derivatives of $\log(|C_{A_i}|/\mu)$ at entry. These are bounded by the same data since $\mu^{-1}$ costs a fixed polynomial on reflected passages. The endpoint and integrated errors are rapidly decreasing with two derivatives by the argument of~\eqref{eq:second-free-defects}. For its positive-order estimate we use directly the difference of the endpoint positions, the incoming free flight and the logarithmic displacement, which involve no spatial derivatives. For direct passages we use the free flight with its integrated force. The full products in~\autoref{prop:joined} therefore bound the first two derivatives of the incoming position by a fixed polynomial.

Finally, if the wall height falls below $\hsub(l_i)/6$ during the part of the bounce under consideration, we differentiate the formulas for $\mu$ and $X$ in Step~3 of~\autoref{prop:impulse-gradient} twice. The integrated errors are rapidly decreasing by the same two estimates, using $\mu(v)-\mu(l_i)$ and $X(v)-X(l_i)-(v-l_i)\mu(l_i)$ for the direct estimate with three derivatives. The lower bound for $\mu$ holds even at the turn. The identity $w_{A_i}\cdot\vb=\mu\tanh X$ and~\eqref{eq:upper-primitive} give the required two derivatives of the partial integral. If the height stays above that level, we use the defining integral directly. In both cases $\ehat(\mathcal D_{A_i,l_i} I_i(v))$ is bounded by a fixed polynomial. Summing over the polynomially many passages proves the implication.

\paragraph{From the reference line to the whole ball.}
For the rates~\eqref{eq:rates-ridge}, we apply~\autoref{prop:moving-entrance} under the hypotheses of~\autoref{prop:finite-passage}. Write $t_{\rm in}$ for the Kasner start preceding $l_i$. For the family of~\autoref{cor:uniform-entry} we have the following estimate from the moment of entry. More generally it holds whenever the passage is complete or the wall height has already decreased to $\hsub(l_i)/6$. For all sufficiently late $t_{\rm in}$ at fixed initial scale we obtain
\be
 \min\Big(\inf_{\Mcal_{t_{\rm in}}}|w_{A_i}\cdot\vb(t_{\rm in})|,\inf_{\Mcal_{l_i}}\mu_\diamond\Big)
 \gtrsim \frac{\fsub(\vatot(t_{\rm in},x_*))}{l_i-t_{\rm in}}
 \gtrsim\max\big((2+l_i)^{-5/6},t_{\rm in}^{-4/3}\big).
\ee
Indeed the free force and the spatial oscillations at $t_{\rm in}$ and $l_i$ are rapidly decreasing, as in~\eqref{eq:normal-velocity-on-initial-ball}. For $a_*=\vatot(t_{\rm in},x_*)$, the radial estimates and ridge separation give $\sqrt {t_{\rm in}}\lesssim a_*\lesssim t_{\rm in}^{2/3}$ and $\vbtot(t_{\rm in},x_*)\gtrsim1/a_*$. Hence $l_i-t_{\rm in}\lesssim t_{\rm in}a_*\lesssim a_*^3$ by~\eqref{eq:finite-passage}. Dividing $\sqrt{a_*}$ by $l_i-t_{\rm in}$ gives both powers. If the threshold has caught up with the trajectory, the stronger estimate~\eqref{eq:entry-ridge-time} already applies on reaching the ridge thickness evaluated at entry.

It follows from~\eqref{eq:rolling-relative-velocity} that bounded inputs suffice at any radius $R\lesssim t_{\rm in}^{-4/3}$ and also at $R\lesssim(2+l_i)^{-7/6}$, with the inputs measured at the radius used. In particular this covers $R=z(t_{\rm in})$ in~\eqref{eq:velocity-shifts} for $D_0\geq4/3$. For the spatial derivatives the required input at this radius follows from Step~4 of~\autoref{prop:velocity-input} whenever its bootstrap hypotheses hold. In this application we use only the estimates up to $t_{\rm in}$ to control that input. The comparison following~\eqref{eq:normal-velocity-on-initial-ball} gives the larger scale $t_{\rm in}^{-7/6}$ as soon as the height has reached the ridge thickness. Before any significant drop in an unfinished passage, we estimate the forces directly. For fixed $\deltab>0$ the inverse radius factor~\eqref{eq:inverse-radius-factor} satisfies $\hder(t_{\rm in})\gtrsim t_{\rm in}^{7/6}$. Thus $\lambda\geq1/6$ in the choice of $R_\infty$ in~\autoref{subsec:common-bootstrap} suffices for the scalar cost $t_{\rm in}^{4/3}$, without changing~\eqref{eq:maximum-pointwise-order}. This comparison alone gives no bound on the inputs in~\eqref{eq:velocity-input-sum}.

\paragraph{Summation before the wall height reaches the lower threshold.}
For the family of~\autoref{cor:uniform-entry}, the count~\eqref{eq:weighted-entrances} allows us to sum the inverses of the incoming speeds over disjoint Kasner epochs. This applies even before the wall height first reaches $\hsub(l_i)/6$ after entry. In fact for $0\leq k\leq2$ we have
\bel{eq:all-entrance-sum}
 \sum_{D\leq 2+l_i<2D}
 \frac{\qnum(l_i)^k}{|w_{A_i}\cdot\vb(l_i,x_*)|}
 \lesssim D^{1-(2-k)/12}.
\ee
Indeed $A_*=\vatot(s_i,x_*)\gtrsim D^{1/3}$ by Step~{\bf 1} of~\autoref{cor:uniform-entry}, and $\qnum(l_i)\lesssim A_*^{1/4}$ by the count~\eqref{eq:weighted-entrances} at $s_i$. Thus each term costs at most $C(l_i-s_i)A_*^{(k-2)/4}$ by~\eqref{eq:uniform-entry}. The free intervals have disjoint interiors. This estimate concerns the scalar denominators before differentiation.

The scalar $I_i(v)$ in~\eqref{eq:accumulated-impulse} is the integral of the active wall bracket from the entrance $l_i$ up to $v$. The operator $\mathcal D_{A_i,l_i}$ in~\eqref{eq:spatial-impulse-operator} differentiates it in the frame at entry and inserts the result, with its sign, into the shear equations at the gravitational wall and the torsion equations at a symmetry wall. At a complete reflection, $Z_i$ in~\eqref{eq:signed-incoming} collects the second derivatives of the incoming coefficient $C_i$, weighted by the incoming normal velocity. More precisely, we have
\be
 Z_{i,d}=(w_{A_i}\cdot\vb(l_i))\,\mathcal D_{A_i,l_i}\big(\ve_d(l_i) C_i\big),\qquad 1\leq d\leq n .
\ee
For $4\leq n\leq9$, under the hypotheses of~\autoref{prop:incoming-second}, we can control the first derivative in~\eqref{eq:upper-propagation} by requiring
\bel{eq:incoming-signed-test}
 \sup_{j:\,r_j\leq t}\Bigl\|\sum_{i\leq j}Z_i\Bigr\|
 +\sup_{i,\ l_i\leq v\leq\min(t,r_i)}\|\ehat(\mathcal D_{A_i,l_i} I_i(v))\|
 \leq C(2+t)^m
\ee
 where the first sum is over complete reflected passages and the second supremum includes every part of a bounce from its entrance to a time reached by the solution, even before the exit. We take all norms on $\Mcal_t$ at $z(t)$. Empty suprema are zero. Here a fixed polynomial means $C(2+t)^m$ with $m$ chosen before $p,p',D_0$ and $C$ uniform in $c$, the cutoff and the endpoint.
For the unshifted shear and torsion bounds,~\autoref{prop:free-signed-test} below uses just the first sum with a specified growth rate. The second supremum applies a further spatial derivative to $\mathcal D_{A_i,l_i} I_i(v)$.

Denote the second supremum by $B(t)$ for this paragraph. Subtracting the partial sums in~\eqref{eq:impulse-gradient-sum} at entry and at the observation time gives $B(t)\leq2H(t)$. Conversely $H(t)\leq\qnum(t)B(t)$ by summation. The count in~\eqref{eq:weighted-entrances} is polynomial. The benefit of the first sum in~\eqref{eq:incoming-signed-test} is that it controls the first derivatives at all free times before we estimate the integrals on unfinished passages.

\paragraph{The wall integral up to the observation time.}
We express both terms of~\eqref{eq:incoming-signed-test} through entrance derivatives, retaining the incoming position at the turn. Fix the wall, times and observation ball under differentiation. At each entrance, including the last on an unfinished passage, set $C_i=C_{A_i}(l_i)$ and $\mathcal J_i f=\ehat(\mathcal D_{A_i,l_i}f)$. The outer derivative also acts on the incoming vector fields.

Consider the portion up to $v_i=\min(t,r_i)$, taking $v_i=t$ if there is no exit yet. In the following test we use only sufficiently late portions on which the reference height reaches $\hsub(l_i)/6$ or less. They include every sufficiently late complete reflection. On such a portion we set
\bel{eq:observed-fraction}
 \begin{aligned}
 \psi_i(v)&=\log\frac{|C_i|}{-w_{A_i}\cdot\vb(l_i)}
                -w_{A_i}\cdot\va(l_i)-(v-l_i)w_{A_i}\cdot\vb(l_i),\\
 \lambda_i(v)&=\frac{1+\tanh\psi_i(v)}2,\qquad
 \theta_i=\lambda_i(v_i,x_*) .
 \end{aligned}
\ee
The incoming normal velocity is strictly negative as shown below. The scalar $\lambda_i$ is the fraction of the integral over a complete reflection attained by the leading profile at the given time. It is close to one at a reflected exit and can be arbitrarily small before the turn.

\begin{proposition}[An entrance criterion for spatial derivatives of the wall integral during a bounce]\label{prop:observed-fraction}
For $4\leq n\leq9$, consider the vacuum solution at the pointwise radius on an interval on which one assumes the rolling, separation and derivative hypotheses of~\autoref{prop:incoming-second}, including~\eqref{eq:velocity-shifts}. The estimate~\eqref{eq:incoming-signed-test} holds if and only if, with a possibly different fixed polynomial, one has
\bel{eq:fraction-entry-test}
 \sup_i\Big(\theta_i\|\mathcal J_i(2w_{A_i}\cdot\va(l_i)-\log|C_i|)\|
         +\theta_i^2\|\mathcal J_i(\log|C_i|-w_{A_i}\cdot\va(l_i))\|\Big)\leq C(2+t)^m .
\ee
The supremum is over the portions specified above. In the differentiated expressions alone one may replace $w_{A_i}\cdot\va(l_i)$ by
\bel{eq:incoming-history}
 \sum_{j<i} G\big(w_{A_i},P(l_i,r_j)w_{A_j}\big)\,\log|C_j| ,
\ee
where the sum runs over the preceding sufficiently late complete reflections. Since $r_j$ is the exit, $P(l_i,r_j)=P(l_i,s_j)$ excludes the reflection at $s_j$ in the convention of~\autoref{prop:joined}.
\end{proposition}

\begin{proof}
\noindent{\bf 1.} \emph{The first derivatives at free times.}
Assume first~\eqref{eq:incoming-signed-test}. By~\autoref{prop:incoming-second}, $\ehat F$ has a fixed polynomial bound at all free times. We prove the same bound starting instead from~\eqref{eq:fraction-entry-test}. On a late complete reflection we have $\theta_i\geq1/2$ by the exit estimate in Step~2 below. After removing the two weights in~\eqref{eq:fraction-entry-test}, we add the first combination to twice the second. This gives $\mathcal J_i \log|C_i|$ directly, also when the incoming height is replaced by~\eqref{eq:incoming-history}.

We apply the proof of~\autoref{prop:incoming-second} with the outer field $W$ now taken in the fixed frame. For $X$ a signed field of $\mathcal D_{A_i,l_i}$ let $J_i=Xf_i$ as in~\eqref{eq:mixed-impulse}. Differentiating $f_i=-(w_{A_i}\cdot\vb(l_i))/C_i$ gives
\bel{eq:log-impulse-transfer}
 WJ_i =-\frac{w_{A_i}\cdot W(X\vb(l_i))}{C_i} -J_i\,\frac{W C_i}{C_i} +\frac{w_{A_i}\cdot\vb(l_i)}{C_i}\,W(X\log|C_i|) +\Bigl(J_i+\frac{w_{A_i}\cdot X\vb(l_i)}{C_i}\Bigr) \frac{w_{A_i}\cdot W\vb(l_i)}{w_{A_i}\cdot\vb(l_i)} .
\ee
Thus the term involving $W(X\log|C_i|)$ enters the error $E_i$ of~\eqref{eq:mixed-recurrence} with a fixed polynomial bound. The only other terms involving unknown derivatives in this identity are $-J_i W C_i/C_i$ and $-W(X^b)(w_{A_i}\cdot\ehat_b\vb(l_i))/C_i$, with $X=X^b\ehat_b$ and summation over $b$. Both act on $\Pi\ehat F$ and have image in the kernel of $\Pi$. Their coefficients have partial sums bounded by $C\omega_j$ by~\autoref{lem:impulse-mixed}. The two derivatives of $\vb$ are controlled by~\eqref{eq:second-free-velocity}. The algebraic transfer is unchanged, with $H_i=\Id$ since $W$ is fixed. Step~3 of that proof therefore applies with no $Z_i$ term. It gives the desired bound for $\ehat F$ at the selected free times, including the entrance of an unfinished passage.

In either direction the differentiated displacement formula of~\autoref{prop:single-wall-endpoints} now bounds $\ehat\va$ at free times by a fixed polynomial, as in Step~3 of~\autoref{prop:impulse-gradient}. Starting from~\eqref{eq:fraction-entry-test}, the bound on $\mathcal J_i \log|C_i|$ at complete reflections now controls $Z_i$. Indeed we differentiate $X C_i=C_i X\log|C_i|$ and use $\ve_d(XC_i)=X(\ve_d C_i)+[\ve_d,X]C_i$. The bracket uses only first derivatives of the frame. Summation over the polynomially many complete reflections proves the first bound of~\eqref{eq:incoming-signed-test} from~\eqref{eq:fraction-entry-test}.

\bse
\vskip.2cm
\noindent{\bf 2.} \emph{Approximation from the entrance up to the current time.}
Put $\widetilde t_i=2+l_i$. All errors called rapidly decreasing in this step are $\Obig_{\nu_*}(\widetilde t_i^{-\nu_*})$ for each fixed $\nu_*>0$. Earlier passages are controlled by~\eqref{eq:finite-radius} and~\eqref{eq:finite-passage}. If the height stays above $\hsub(l_i)/6$, the integral defining $I_i$ and its first two derivatives are rapidly decreasing by the polynomial bounds on the solution from the entrance $l_i$ up to the time under consideration. Otherwise the normal acceleration is nonnegative up to a rapidly decreasing error. The drop from $\hsub(l_i)/3$ and the duration bound~\eqref{eq:finite-passage} give $-w_{A_i}\cdot\vb(l_i)\gtrsim \widetilde t_i^{-2}$ first at $x_*$ and then on the ball by spatial fluctuation. For the rates~\eqref{eq:rates-ridge} under~\eqref{eq:ann-radial}, the preceding Kasner comparison improves this lower bound to $c \widetilde t_i^{-5/6}$, since the free force is rapidly decreasing. The full Gevrey norm of $1/(w_{A_i}\cdot\vb(l_i))$ is therefore bounded by a fixed polynomial. Here we use the smallness of the homogeneous Gevrey seminorm of the incoming normal velocity as in Step~2 of~\autoref{prop:impulse-gradient}.

We return to the phase $X$ of~\autoref{def:local-trajectories}. Since $\del_v(\mu^2)$ is rapidly decreasing by the normal energy identity and the increment bound for the active coefficient, $\mu\gtrsim \widetilde t_i^{-2}$ from the entrance to the time under consideration. The smallness of the homogeneous Gevrey seminorm of $\mu^2$ yields a polynomial bound for the full norm of $\mu^{-1}$. The identity at entry gives $\mu(l_i)+w_{A_i}\cdot\vb(l_i)=\Obig_{\nu_*}(\widetilde t_i^{-\nu_*})$, and
\be
 X(l_i)=\log(2|C_i|)-w_{A_i}\cdot\va(l_i)-\log\big(\mu(l_i)-w_{A_i}\cdot\vb(l_i)\big).
\ee
Using the evolution of $\mu,X$ and the primitive identity~\eqref{eq:upper-primitive}, we obtain the following estimates uniformly for $l_i\leq v\leq v_i$
\bel{eq:partial-frozen-integral}
 X(v)=\psi_i(v)+\Obig_{\nu_*}(\widetilde t_i^{-\nu_*}),\qquad
 I_i(v)=-\frac{w_{A_i}\cdot\vb(l_i)}{C_i}\lambda_i(v)+\Obig_{\nu_*}(\widetilde t_i^{-\nu_*}) .
\ee
\ese
At a complete reflected exit the normal speed is positive and the exit potential is rapidly decreasing. Thus $1-\lambda_i(r_i)$ is rapidly decreasing as well.

We justify the errors through two derivatives without losing uniformity in $c$. For the increments of $\mu$, of $X-(v-l_i)\mu(l_i)$ and the error in~\eqref{eq:upper-primitive}, the differentiated equations give $C_{\nu_*} c^{-1}\widetilde t_i^{-2\nu_*}$ at order two, and $C_{\nu_*}\widetilde t_i^{-2\nu_*}$ for its zeroth summand, as in~\eqref{eq:second-free-defects}. Indeed at most one fourth derivative occurs, and the fixed orders of~\eqref{eq:velocity-shifts} cover that derivative in the zeroth summand. Directly from the endpoint expressions and the defining integral of $I_i$, three derivatives cost at most $C\widetilde t_i^M$ for some exponent $M$ in the bootstrap bounds. For $X$ we differentiate using the formula in Step~3 of~\autoref{prop:impulse-gradient}, whose denominator is $\mu$. The positive summands at order two therefore cost at most $\min(Cc\widetilde t_i^M,C_{\nu_*} c^{-1}\widetilde t_i^{-2\nu_*})$. Taking the geometric mean proves rapid decrease. The identities at entry and composition with $\tanh$ preserve these bounds. In particular the homogeneous Gevrey seminorm of the phase and its spatial oscillation are small by~\eqref{eq:velocity-shifts}, the duration estimate and the choice of $D_0$ after $p$.

\bse
\vskip.2cm
\noindent{\bf 3.} \emph{The two weights.}
With the first derivative bounds of Step~1, differentiating~\eqref{eq:partial-frozen-integral} gives
\bel{eq:observed-impulse}
 \begin{aligned}
 \mathcal J_i I_i(v)
 &=\frac{w_{A_i}\cdot\vb(l_i)}{C_i}\lambda_i(v)
 \Big(\mathcal J_i(2w_{A_i}\cdot\va(l_i)-\log|C_i|)+2\lambda_i(v)\mathcal J_i(\log|C_i|-w_{A_i}\cdot\va(l_i))\Big)
\\
 &\quad+E_i(v),\qquad \|E_i(v)\|\leq C(2+t)^{m_1}.
 \end{aligned}
\ee
Here $m_1$ is fixed independently of the exponents in the bootstrap bounds. Indeed, differentiating $\lambda_i$ with respect to its phase gives $2\lambda_i(1-\lambda_i)$. The other terms use only first derivatives, two derivatives of the incoming velocity, or the rapidly decreasing errors of Step~2. At the turn of the profile the coefficient of $\mathcal J_i \log|C_i|$ vanishes pointwise and the coefficient of $\mathcal J_i(w_{A_i}\cdot\va(l_i))$ is $(w_{A_i}\cdot\vb(l_i))/(2C_i)$.

For any fixed $v$ write $\Delta=\psi_i(v)-\psi_i(v,x_*)$. Then
\be
 \frac{\lambda_i(v)}{\lambda_i(v,x_*)}
 =\frac{e^{2\Delta}}{1+\lambda_i(v,x_*)(e^{2\Delta}-1)} .
\ee
\ese
The ratio is uniformly close to one in the Gevrey algebra by Step~2. Since $\lambda_i(v,x_*)$ increases with $v$,~\eqref{eq:fraction-entry-test} bounds~\eqref{eq:observed-impulse} at every time reached during the bounce. Conversely, if $\theta_i<2\lambda_i(l_i,x_*)$, both weighted expressions are rapidly decreasing by the entrance height and the bootstrap bounds. Otherwise take $v_i$ and the time when $\lambda_i(v,x_*)=\theta_i/2$. After division by the incoming prefactor the coefficient pairs of the two weighted expressions have the form $(r,2r^2)$ with $r=\lambda_i(v)/\theta_i$. These pairs are uniformly close to $(1,2)$ and $(1/2,1/2)$. The inverse is uniformly bounded in the same algebra. This gives~\eqref{eq:fraction-entry-test} without dividing an error by $\theta_i$.

\vskip.2cm
\noindent{\bf 4.} \emph{The preceding displacements.}
We apply~\autoref{prop:joined} at $l_i$ and use the displacement in~\autoref{prop:single-wall-endpoints}. The contribution of $\log|C_j|$ to the height is precisely~\eqref{eq:incoming-history}. Applying $\mathcal J_i$ to the remaining terms costs a fixed polynomial. Indeed the free velocity has two controlled derivatives by~\eqref{eq:velocity-free-input} and~\eqref{eq:second-free-velocity}, as does $\log\mu(l_j)$ by the entrance identity of Step~2. The errors in the displacement have the same rapid decrease through order two as in Step~2, using the endpoint position difference for the direct estimate with three derivatives. The derivative of the incoming field in $\mathcal J_i$ is bounded by Step~1. Each full product has the bound~\eqref{eq:euclidean-reflection-products}, and the number of terms is polynomial by~\eqref{eq:weighted-entrances}. This proves the replacement in both directions.
\end{proof}

\paragraph{Transport of the earlier displacements.}
We project the ordered product onto the incoming wall and keep track of the duration of each earlier passage when estimating the inverse normal speed. The wall-coefficient growth exponents $\gamma_1,\gamma_2$ in~\eqref{eq:algebraic-exponents} control the first and second spatial derivatives at entry. Summation over the completed passages leads to the power $\gamma_2-1/3$. For the last, possibly unfinished, passage we must also control the square of a first derivative, giving the power $2\gamma_1-1/6$, and the terms depending on its duration. The exponent $2$ covers the remaining terms, including those due to the duration of the passage.

\begin{corollary}[Power bounds for the signed sum and the integral during the last bounce]\label{cor:partial-power}
Under the hypotheses of~\autoref{prop:incoming-second}, for any exponents as in~\eqref{eq:algebraic-exponents}, one has
\bel{eq:observed-power}
 \sup_{j:\,r_j\leq t}\Bigl\|\sum_{i\leq j}Z_i\Bigr\|
 +\sup_{i,\ l_i\leq v\leq\min(t,r_i)}\|\mathcal J_i I_i(v)\|
 \leq C(\log t)^3(2+t)^{\max(2,\,\gamma_2-1/3,\,2\gamma_1-1/6)}.
\ee
The same bound holds for $H(t)$ in~\eqref{eq:impulse-gradient-sum} and for $\|\ehat U(t)\|_{G^\infty_{s,z(t)}(\Mcal_t)}$. The constant is uniform in $c$, the cutoff and the endpoint.
\end{corollary}

\begin{proof}
\bse
\noindent{\bf 1.} \emph{The incoming height.}
Write $\widetilde t_i=2+l_i$, $\ell_i=\log l_i$, $B_1=\max(1,\gamma_1)$ and $B_2=\max(13/6,\gamma_2)$, so $B_2\geq2B_1$. For $\nu=1,2$ we claim that
\bel{eq:height-transported}
 \|\ehat^\nu(w_{A_i}\cdot\va(l_i))\|\lesssim \ell_i^\nu \widetilde t_i^{B_\nu+1/6}.
\ee
Indeed the normalized heights at entrance and exit are bounded by~\eqref{eq:geometric-ridge-bounds}. The sum of the distances at the reflected minima is bounded by the count~\eqref{eq:weighted-entrances} and the height bound of~\autoref{prop:linear-depth}, since on each dyadic block its contribution is $\Obig(t_{\rm d}^{-1/3}(\log t_{\rm d}))$. Applying~\eqref{eq:rolling-whole-transport} in the norm at the two endpoints, with the radial comparison of Step~2 of~\autoref{lem:weighted-entrances}, gives
\bel{eq:wall-pair-transport}
 |G(w_{A_i},P(l_i,r_j)w_{A_j})|
 \lesssim \rho(l_i)/\rho(r_j)\lesssim\sqrt{\widetilde t_i/(2+r_j)} .
\ee
For $\log|C_j|$ in~\eqref{eq:incoming-history},~\autoref{lem:algebraic-gain} gives $\|\ehat^\nu \log|C_j|\|\lesssim\ell_j^\nu \widetilde t_j^{\gamma_\nu}$. Summing~\eqref{eq:wall-pair-transport} on the blocks $t_{\rm d}\leq l_j<2t_{\rm d}$ costs at most $C\sqrt{\widetilde t_i}\sum_{t_{\rm d}}(\log t_{\rm d})^\nu t_{\rm d}^{\gamma_\nu-1/3}$, as required.

For the other logarithm put $d_j=r_j-l_j$. By~\autoref{prop:linear-depth} and the entrance comparison of Step~2 of~\autoref{prop:observed-fraction}, $\|\mu(l_j)^{-1}\|\lesssim d_j$ at late reflected entrances. By~\eqref{eq:velocity-free-input} and~\eqref{eq:second-free-velocity}, the first two derivatives of $\log\mu(l_j)$ cost respectively
\be
 C d_j\widetilde t_j^{1/6},\qquad C\big(d_j\widetilde t_j^{2/3}+d_j^2 \widetilde t_j^{1/3}\big).
\ee
After multiplication by~\eqref{eq:wall-pair-transport}, their sums are $\Obig(\widetilde t_i^{7/6})$ and $\Obig(\widetilde t_i^{7/3})$. Here we use $\sum_{j<i}d_j\leq \widetilde t_i$, $\widetilde t_j\leq 2+r_j$ and $d_j\leq 2+r_j$.

To estimate the remaining terms, we subtract $(l_i-t_0)$ times the velocity identity from the position identity of~\autoref{prop:joined}. Thus the force and the velocity defects are multiplied by $t_0-v$ and $t_0-s_j$, respectively. On each free or direct segment $P$ is constant, so we integrate the force term by parts using the velocity increment from the left endpoint. The length and the endpoint times cost only powers of the starting time by~\eqref{eq:finite-passage}. Thus all weighted errors are summable through two derivatives by~\eqref{eq:second-free-defects} and Step~4 of~\autoref{prop:observed-fraction}. Transporting these errors and the initial position costs $\Obig(\widetilde t_i^{2/3})$ by~\eqref{eq:euclidean-reflection-products} and~\eqref{eq:ann-margin}--\eqref{eq:ann-radial}. The first two derivatives of $(l_i-t_0)\vb(l_i)$ cost $\Obig(\widetilde t_i^{7/6})$ and $\Obig(\widetilde t_i^{5/3})$. This proves~\eqref{eq:height-transported}.
\ese

\bse
\vskip.2cm
\noindent{\bf 2.} \emph{The integral from the entrance to the observation time.}
It remains to consider a portion reaching $\hsub(l_i)/6$. Put $d_i=v_i-l_i$. The drop in height in Step~2 of~\autoref{prop:observed-fraction} gives $\|1/(w_{A_i}\cdot\vb(l_i))\|\lesssim d_i/\hsub(l_i)$, which we can further bound by $C\min(d_i \widetilde t_i^{-1/6},\widetilde t_i^{5/6})$ for~\eqref{eq:rates-ridge} under~\eqref{eq:ann-radial}. The upper bound for the speed in Step~3 of~\autoref{lem:weighted-entrances} uses only the entrance, hence $\|f_i\|\lesssim\ell_i \widetilde t_i^{-1/2}$ even here. From~\eqref{eq:observed-fraction} and~\eqref{eq:height-transported}, the first and second derivatives of both $\psi_i(v)$ and $\log|f_i|$ cost at most
\be
 C\big(\ell_i \widetilde t_i^{B_1+1/6}+d_i \widetilde t_i^{1/6}\big),\qquad
 C\big(\ell_i^2 \widetilde t_i^{B_2+1/6}+d_i\widetilde t_i^{2/3}+d_i^2 \widetilde t_i^{1/3}\big),
\ee
respectively. Differentiating~\eqref{eq:partial-frozen-integral} twice costs the second bound plus the square of the first, multiplied by $C\|f_i\|$, up to a rapidly decreasing error. The derivatives of $\tanh$ are uniformly bounded in the algebra by the smallness of the homogeneous Gevrey seminorm of the phase. The term from differentiating the incoming field costs at most the same amount, since the first frame derivatives are $\Obig(\widetilde t_i^{\gamma_1})$ by the proof of~\autoref{lem:algebraic-gain}. We obtain
\be
 \|\mathcal J_i I_i(v)\|
 \lesssim \ell_i^3\big(\widetilde t_i^{B_2-1/3}+\widetilde t_i^{2B_1-1/6}+d_i\widetilde t_i^{1/6}+d_i^2 \widetilde t_i^{-1/6}\big).
\ee
\ese
Since $d_i\leq2+t$, this proves the estimate for the second supremum in~\eqref{eq:observed-power}. The first follows from~\autoref{lem:algebraic-gain}.

\bse
\vskip.2cm
\noindent{\bf 3.} \emph{The sum and the solution.}
For each partial sum defining $H(t)$ we use Step~2 only on the last unfinished passage. At all preceding reflected exits we differentiate the quotient $f_i$ directly. By~\eqref{eq:second-free-defects} and~\eqref{eq:algebraic-gain} we have
\be
 \|\mathcal J_i I_i(r_i)\|
 \lesssim \ell_i^3\big(\widetilde t_i^{2/3}+\widetilde t_i^{1/6+\gamma_1}+\widetilde t_i^{\gamma_2-1/2}\big).
\ee
The three terms correspond to two, one or no derivatives on the numerator, including one derivative on the incoming field in the last two cases. Summing on dyadic blocks costs $\widetilde t_i^{1/6}$ by~\eqref{eq:weighted-entrances}. Since $\gamma_1>1/2$, we have $\gamma_1+1/3\leq2\gamma_1-1/6$. This proves the bound for $H(t)$.

In the proof of~\eqref{eq:upper-free-F}, the sum of the terms independent of $\ehat F$ apart from the spatial derivatives of the wall integrals is at most $C(\log t)(2+t)^{1/2}$ by the same count. Thus the bound holds for $\ehat F$ at free times. From the entrance of a bounce to the current time, Step~2 gives
\be
 \|\ehat I_i(v)\|+\|\ehat\vb(v)\|
 \lesssim \ell_i^2\big(\widetilde t_i^{B_1-1/3}+d_i \widetilde t_i^{-1/3}\big)
\ee
\ese
by~\eqref{eq:partial-frozen-integral}, the normal equation and the rapidly decreasing tangential force. For the velocity we use $\mu\tanh X$ and $\|\mu\|\lesssim \widetilde t_i^{-1/2}$. On portions staying above $\hsub(l_i)/6$ the velocity increment and $I_i(v)$ have rapidly decreasing derivatives. In~\eqref{eq:upper-transfer} the derivative of the exponential thus costs at most the right-hand side times $C \widetilde t_i^{1/6}$ after multiplication by $F(l_i)$. Finally, integrating $\ehat\vb$ for the position costs at most $C(\log t)^2((2+t)^{B_1+2/3}+(2+t)^2)$. These powers are covered by~\eqref{eq:observed-power}.
\end{proof}

\subsection{Signed sums at free times and estimates of the incoming coefficients}
\label{subsec:missing-directions}

\paragraph{A common exponent inside and outside the bounces.}
For given bootstrap exponents $p,p'$ we call $(\gamma_1,\gamma_2)$ \niceword{admissible growth exponents for the incoming wall coefficients} for this common bound if they satisfy~\eqref{eq:algebraic-exponents} for some $0<\delta<1/3$ and $p>\max(2,\gamma_2-1/3,2\gamma_1-1/6)$. The strict inequality absorbs the logarithmic factor in~\eqref{eq:observed-power}. Such a pair exists precisely when
\bse
\bel{eq:common-exponent-range}
 2<p<\frac{2(n-3)}{3}+\frac16,\qquad
 p'<p+\frac{n-2}{3}.
\ee
Indeed, $p-(n-3)\delta\leq\gamma_1<(p+1/6)/2$ gives $p<2(n-3)\delta+1/6$. Likewise $p'-(n-3)\delta\leq\gamma_2<p+1/3$ gives $p'<p+(n-3)\delta+1/3$. Since $\delta<1/3$ and $n>3$, both restrictions in~\eqref{eq:common-exponent-range} are strict. Conversely, under~\eqref{eq:common-exponent-range} we first choose $\delta<1/3$ close enough to $1/3$ for these two strict inequalities on $p,p'$ to hold. The interval below is then nonempty, and $2\gamma_1<p+1/6$ ensures that the following choice meets all the requirements
\be
 \max\big(1/2,p-(n-3)\delta\big)<\gamma_1<(p+1/6)/2,\qquad
 \gamma_2=\max\big(2\gamma_1,p'-(n-3)\delta\big).
\ee
\ese
The restriction on a common exponent has different consequences according to the dimension.
\bei
\item \emph{For $n=4,5$} the upper endpoints for $p$ are $5/6$ and $3/2$, respectively. Both are below the required lower bound $2$.
\item \emph{For $6\leq n\leq9$} the upper endpoint is at least $13/6$. We can choose $p$ in this interval, but shifting derivatives in the original norm costs a power of $1/z(t)$ per derivative. This argument does not give $p'<p+(n-2)/3$.
\eei
In both cases we estimate the solution separately at free times and during the current passage. Under the geometric assumptions of~\autoref{thm:cusp-closure} below, Steps~3 and~4 of its proof use the time between encounters and the projection onto the active coefficient at an auxiliary Gevrey radius. Step~5 recovers the original index $s$ by treating the orders below $J(t)$ and the higher orders separately. Step~6 then estimates the current passage up to the observation time. This argument does not require~\eqref{eq:common-exponent-range}.

We spell out which estimates suffice when using~\autoref{prop:impulse-gradient}. If the first line of~\eqref{eq:velocity-shifts} is assumed with constant $B$ and exponent $p$, then splitting off the last index gives
\bel{eq:positive-provisional}
 \|U(t)\|_{\dot{G}^\infty_{s,z|K(t)}}\leq B z(t)(2+t)^p\leq B c(2+t)^{p-D_0}.
\ee
Here the left-hand side is the positive-order seminorm. Thus for $D_0>p$ its contribution to the normalized pointwise bound is uniformly small as $c$ decreases, even when the observation stops inside a bounce. The target amplitudes in~\eqref{std-rolling-high} are bounded below. Once the order-zero terms have a fixed strict margin,~\eqref{eq:positive-provisional} supplies the pointwise inequality of~\eqref{eq:common-rows} independently of the energy. At a late exit~\eqref{eq:velocity-full-tail} also controls the additional spatial derivatives with the indicated shifts, evaluated at the new, no larger radius.

By~\autoref{lem:last-window}, only $j<J(t)$ remains in~\eqref{eq:impulse-gradient-sum}, uniformly in $c$, even for orders below the old cutoff. Suppose this signed sum is bounded by $C_H(2+t)^m$ on bootstrap intervals with $m$ fixed before $p,D_0$. Choose $p>M+m$ and then $D_0$ as in~\eqref{eq:upper-propagation}. For bootstrap constants independent of $c$, division by $B(2+t)^p$ gives $o(1)$ uniformly in $c$. On the remaining fixed initial interval, decreasing $c$ makes the homogeneous Gevrey seminorm of $\ehat U$ small by~\eqref{eq:finite-radius}. Order zero requires a bound with exponent independent of $D_0$. Given this bound, choose $p,B$ initially with strict margin, also covering the unshifted sum by~\eqref{eq:positive-provisional} and the order-zero bounds for $U$. This improves the first line of~\eqref{eq:velocity-shifts}. The second still requires separate estimates through $m_{\rm Sob}+5$.

\paragraph{Normal derivatives at free times.}
For $\vS,\vT$ in~\autoref{thm:rolling-existence-conditional}, tracking the first derivative at the next entrance avoids differentiating every partial transfer as in~\eqref{eq:incoming-signed-test}. Assume $4\leq n\leq9$ and the bootstrap hypotheses of~\autoref{prop:incoming-second} with the weaker first derivative test following~\eqref{eq:velocity-shifts}. In~\autoref{prop:velocity-input} only the exponents in discarded terms need to have small homogeneous Gevrey seminorms. We retain the active coefficient and use the full incoming list for complete transfers.
We allow $C\qnum^{\gamma_{\rm b}}$, $1\leq\gamma_{\rm b}<2$, in the first line of~\eqref{std-rolling-zero} at free times and polynomial growth inside bounces, keeping the order-two and frame hypotheses. By~\eqref{eq:derivative-walls} these components are subdominant. Their weighted shear and connection terms in Step~1 of~\autoref{prop:five-energy} retain exponential decay. Polynomial amplitudes suffice elsewhere and in~\eqref{eq:velocity-full-tail}. We use~\eqref{eq:upper-transfer} and the reflection defects independently of~\eqref{eq:projected-free}. Fix selected times and labels and take norms on $\Mcal_t$ at $z(t)$ as in~\eqref{eq:incoming-signed-test}. At every entrance, even without an exit, put $\widetilde t_i=2+l_i$, $u_i=w_{A_i}\cdot\vb(l_i)$, $C_i=C_{A_i}(l_i)$, $q_i=\qnum(l_i)$ and $\ell_i=\log l_i$.
\begin{lemma}[Derivatives of the incoming normal speed and bounds on the inverse coefficient]\label{lem:free-normal-jets}
Let $4\leq n\leq9$. Under the bootstrap bounds and the first derivative test specified above, at every sufficiently late entrance one has
\be
 \|\ehat u_i\|+\widetilde t_i^{-1/2}\|\ehat\ehat u_i\|+\|C_i^{-1}\|\leq C .
\ee
The bound is uniform in $c$, the truncation and the observation time.
\end{lemma}

\begin{proof}
\noindent{\bf 1.} \emph{The first normal derivative.}
For a fixed field $\ehat_l$, set $X=\ehat_l\vb$. We first work pointwise on the observation ball. At free times $|X|\lesssim\qnum$ by~\eqref{eq:velocity-free-input}, and $G(\vb,X)$ is rapidly decreasing by the differentiated Hamiltonian constraint in the proof of~\autoref{prop:velocity-input}. Since $X$ is reflected up to a rapidly decreasing error, $G(X,X)$ has summable increments. For $G(\va,X)$ the free flight contributes only the integral of $G(\vb,X)$ and rapidly decreasing errors. On a complete reflection,~\autoref{prop:single-wall-endpoints} gives
\bse
\be
 G(\va,X)(r_i)-G(\va,X)(l_i)
 =-\log\big(|C_i|/\mu(l_i)\big)\,w_{A_i}\cdot X(l_i)
   +\Obig_{\nu_*}(\widetilde t_i^{-\nu_*})
\ee
for every fixed $\nu_*>0$. Indeed the flight term is $(r_i-l_i)G(\vb,X)(l_i)$ and the reflection reverses the normal component of $X$. The logarithm is $\Obig(\ell_i)$ by~\autoref{prop:linear-depth} and~\eqref{eq:finite-passage}. Direct passages contribute summable errors. Thus $|G(\va,X)(l_i)|\lesssim 1+q_i^2\ell_i$ by~\eqref{eq:velocity-free-input}. Since $q_i\lesssim \widetilde t_i^{1/6}$ and $\rho(l_i)\asymp\sqrt{\widetilde t_i}$, we obtain
\be
 |X|_{\va^{\text{unit}}}^2=G(X,X)+2G(\va,X)^2/\rho^2\lesssim1 .
\ee
\ese
The wall normal has bounded norm at this entrance by the height bound and~\eqref{eq:geometric-ridge-bounds}. This controls $w_{A_i}\cdot X(l_i)$. The homogeneous Gevrey seminorm of $\ehat u_i$ is at most $Cz(t) \widetilde t_i^{2/3}$ by~\eqref{eq:second-free-velocity}.

\vskip.2cm
\noindent{\bf 2.} \emph{The second normal derivative.}
Apply the twice differentiated velocity identity of~\autoref{prop:joined} up to $l_i$. In~\eqref{eq:rolling-whole-transport} use the norm at the reference point and take the normal component only at $l_i$. The sum of the distances at the minima is bounded as in the proof of~\eqref{eq:wall-pair-transport}. The cost for a vector introduced at a free time $v$ is at most $C\rho(l_i)|\,\cdot\,|_{\va^{\text{unit}}(v)}/\rho(v)$. Conversion at $v$ costs at most a polynomial in $2+v$, absorbed by~\eqref{eq:second-free-defects}. We sum the defects over the free segments and complete passages, using the whole ordered product for each defect. This proves the bound $C\sqrt{\widetilde t_i}$ at every order in the norm.

\vskip.2cm
\noindent{\bf 3.} \emph{A visit to each wall.}
For every wall $B$ put $L_B=-G(w^B,\va)$ on the reference line labelled $x_*$. By~\autoref{lem:edge-basis} the edges are future causal and distinct edges have strictly negative pairing. At most one height can be less than $\fsub(\vatot)$. Expanding in the edge basis and using~\eqref{eq:squeezing-global-ridge}, we get
\be
 c_1(2+t)^\eta\leq L_B\leq C(2+t),\qquad
 0\leq\del_t L_B\lesssim\vbtot\lesssim(2+t)^{-\eta}.
\ee
Let $t=\widetilde t_*-2$ be a sufficiently late free time. Choose $1<\alpha<\beta$ with $\alpha\eta>1$ and $\beta\eta>\alpha$. If the history reaches $t=\widetilde t_*^\beta-2$ without an entrance at $B$, the active accelerations have zero pairing with $w^B$ by duality. Hence $\del_t^2 L_B=\Obig_{\nu_*}((2+t)^{-\nu_*})$ for all $\nu_*$, also on an unfinished passage. Integrating backwards from $t=\widetilde t_*^\beta-2$ gives $\del_t L_B\lesssim \widetilde t_*^{-\beta\eta}$ throughout. At $t=\widetilde t_*^\alpha-2$ this gives $L_B\lesssim \widetilde t_*+\widetilde t_*^{\alpha-\beta\eta}$, contradicting the lower bound. We may start at the first free time after a fixed late time. Its time is bounded by~\eqref{eq:finite-passage} if reached.

\vskip.2cm
\noindent{\bf 4.} \emph{Variation of the coefficients.}
At a free time the term $\mathcal D_{A_i,l_i} I_i(r_i)$ has zero projection onto every $C_B$ for $n\geq4$. From~\eqref{eq:upper-transfer} and the entrance bounds for $F$, the sum of the absolute increments of these coefficients between consecutive free times after $t=\widetilde t_*-2$ is at most
\be
 C\sum_{\widetilde t_i\geq \widetilde t_*} q_i^{\gamma_{\rm b}}\ell_i |u_i(x_*)|+\Obig_{\nu_*}(\widetilde t_*^{-\nu_*})
 \lesssim \widetilde t_*^{-(2-\gamma_{\rm b})/6}(1+\log \widetilde t_*).
\ee
The sum is over complete reflections. We use the dyadic estimate in~\autoref{lem:weighted-entrances}, including the rapidly decreasing free and direct errors. By Step~3, if the history reaches $t=\widetilde t_*^\beta-2$, each wall has an entrance by then. At that time, wall separation identifies the selected wall throughout the observation ball, so its coefficient has modulus at least $c_2/(1+\beta\log \widetilde t_*)$ by~\eqref{eq:rolling-coefficients}. Choose $\widetilde t_*$ at the outset so large that the variation is less than half this lower bound. If the history stops earlier, the same lower bound applies whenever the solution reaches the entrance of a bounce at that wall. This argument uses only the history up to $t$. Finally the homogeneous Gevrey seminorm of $C_i$ is $\Obig(z(t)\widetilde t_i^p)$, so the geometric series gives the bound on $1/C_i$.
\end{proof}

\paragraph{A test using only completed reflections.}
The unshifted shear and torsion require only one derivative of the integral $I_i(v)$ in~\eqref{eq:upper-transfer}, hence no second supremum in~\eqref{eq:incoming-signed-test}. The second derivative enters only in propagating the first derivative of $F$ through complete reflections.

We distinguish the growth exponent $\gamma_{\rm b}$ in the number of bounces from the \niceword{growth exponent in time at free times} $\gamma_{\rm f}$. The lower bounds on $\gamma_{\rm f}$ cover the contribution of the second derivatives of the velocity and the sums over groups of bounces. The upper bound allows the resulting time weight to pass from level $n-2$ to the active coefficient.

\begin{proposition}[A signed sum at free times and the integral during the last bounce]\label{prop:free-signed-test}
Under the hypotheses of~\autoref{lem:free-normal-jets}, let
\bse
\be
 \max\big(2/3,(2\gamma_{\rm b}+1)/6\big)\leq\gamma_{\rm f}\leq1/2+(n-3)/3 .
\ee
For each time $v$ reached by the solution, one takes both suprema over times up to $v$ on the same spatial ball and at the same Gevrey radius. The following bounds are equivalent.
\be
 \sup_{j:\,r_j\leq v}\Bigl\|\sum_{i\leq j}Z_i\Bigr\|\lesssim(2+v)^{\gamma_{\rm f}}
 \quad\Longleftrightarrow\quad
 \sup_{w\leq v,\ w\ {\rm free}}\|\ehat F(w)\|\lesssim(2+v)^{\gamma_{\rm f}} .
\ee
The sums use~\eqref{eq:signed-incoming} on complete reflected passages only. From every late entrance up to any observation within the passage, either estimate gives
\be
 \|\ehat C_i\|\lesssim\sqrt{\widetilde t_i},\qquad
 \|\mathcal D_{A_i,l_i} I_i(v)\|\lesssim\sqrt{\widetilde t_i},
 \qquad \|\mathcal D_{A_i,l_i} I_i(r_i)\|\lesssim1
 \quad\text{if the solution reaches the exit}.
\ee
\ese
At free times one then recovers the linear bound in the bounce count in~\eqref{eq:velocity-return-cost} and the first line of~\eqref{std-rolling-zero}. If the test holds with each observation as endpoint, using both one-sided radii at exits, the first line of~\eqref{std-rolling-high} holds with a strict margin at $R=z(t)$ for all sufficiently late times.
\end{proposition}
The exponent $\gamma_{\rm f}$ measures growth in time, whereas $\gamma_{\rm b}$ measures growth in the number of completed passages.

\begin{proof}
\noindent{\bf 1.} \emph{The cost of a complete reflection.}
We use the recurrence~\eqref{eq:mixed-recurrence} with $Y_i=(\ve_d F(l_i))_d$. We can begin at a fixed late time since the finitely many earlier contributions are uniformly bounded. We keep the indices of complete reflections only, absorbing intervening direct passages and free flights in the errors. We stop at any free time. Write $\omega_i=\widetilde t_i^{\gamma_{\rm b}/6}$ and $\alpha_i=\widetilde t_i^{-1/2}$. The count~\eqref{eq:weighted-entrances} gives $\sum \omega_i\alpha_i<\infty$ uniformly. We claim that the matrices and errors in that recurrence satisfy
\bse
\be
 \|B_i\|\lesssim\alpha_i,\quad
 \|N_i\|\lesssim \omega_i\alpha_i,\quad
 \Bigl\|\sum_{i<j}M_i\Bigr\|\lesssim \omega_j,\quad
 \|E_i\|\lesssim\sqrt{\widetilde t_i},\quad \|\Pi E_i\|\lesssim \omega_i .
\ee
Indeed $\|f_i\|=\|u_i/C_i\|\lesssim\alpha_i$ by~\autoref{lem:free-normal-jets} and the entrance speed bound in~\autoref{lem:weighted-entrances}. The part of $W f_i$ independent of $W C_i$ is bounded, so its contribution to the algebraic increment is $\Obig(\omega_i)$. For $J_i=X f_i$ the last term of~\eqref{eq:mixed-impulse} simplifies exactly to
\be
 \Bigl(J_i+\frac{Xu_i}{C_i}\Bigr)\frac{Wu_i}{u_i}
 =\frac{(X C_i)(W u_i)}{C_i^2}.
\ee
\ese
We include its coefficient of $X C_i$ in $M_i$. The terms with one derivative of $u_i$ multiplying a derivative of $C_i$ or of a frame entry have bounded coefficients by~\autoref{lem:free-normal-jets}. Only the coefficient involving $J_i$ still requires signed summation. We use~\eqref{eq:velocity-return-cost} and summation by parts on the visits to each wall. By Step~4 of~\autoref{lem:free-normal-jets} the inverse coefficients $1/C_i$ have bounded total variation on these visits. The same holds for the frame matrices and $H_i$ since $\|H_i-\Id\|\lesssim\alpha_i$. The term containing $\ehat\ehat u_i$ costs $\Obig(\sqrt{\widetilde t_i})$ and lies in the kernel of $\Pi$. The term differentiating the frame in $W(Xu_i)$ acts on $\Pi Y_i$. This proves the claims, including the projected error bound.

\vskip.2cm
\noindent{\bf 2.} \emph{The two implications at free times.}
In any prefix the maxima of the norms of the partial sums of $Z_i$ and of $H_iZ_i/C_i^2$ are comparable. Indeed different walls occupy disjoint components, and on each wall both the multiplier and its inverse are bounded with bounded total variation. We apply summation by parts in each direction. With $h_i=\max(\|\Pi Y_i\|,\|Y_i\|/\omega_i)$ we have
\bse
\be
 \|\Pi(Y_{i+1}-Y_i)\|\lesssim \omega_i\alpha_i h_i+\omega_i,\qquad
 \Bigl\|\sum_{i<j} M_i\Pi Y_i\Bigr\|
 \lesssim \omega_j\Bigl(\|\Pi Y_1\|+\sum_{i<j}\|\Pi(Y_{i+1}-Y_i)\|\Bigr).
\ee
Here and below the final index may designate the last free observation. For the forward implication sum~\eqref{eq:mixed-recurrence} and divide by $\omega_j$ only in the full estimate. Since $\sum_{i<j}\omega_i\lesssim \widetilde t_j^{(1+\gamma_{\rm b})/6}$ and $\sum_{i<j}\sqrt{\widetilde t_i}\lesssim \widetilde t_j^{2/3}$, we obtain
\be
 h_j\lesssim \widetilde t_j^{\gamma_{\rm f}-\gamma_{\rm b}/6}
                 +\sum_{i<j} \omega_i\alpha_i h_i .
\ee
Discrete Gronwall gives $\|Y_j\|\lesssim \widetilde t_j^{\gamma_{\rm f}}$. Conversely, if $\|Y_i\|\lesssim \widetilde t_i^{\gamma_{\rm f}}$, projecting the recurrence gives
\be
 \|\Pi(Y_{i+1}-Y_i)\|\lesssim\alpha_i \widetilde t_i^{\gamma_{\rm f}}
              +\omega_i\alpha_i\|\Pi Y_i\|+\omega_i .
\ee
\ese
The first term sums to $\Obig(\widetilde t_j^{\gamma_{\rm f}-1/3})$ by dyadic summation. Gronwall and then summation of the increments bound the total variation up to $j$ by $C(\widetilde t_j^{(1+\gamma_{\rm b})/6}+\widetilde t_j^{\gamma_{\rm f}-1/3})$. The preceding bound for the sum with $M_i$ is therefore $\Obig(\widetilde t_j^{\gamma_{\rm f}})$. Telescoping the full recurrence proves the reverse implication. We use the uniform equivalence of the two frames only at the times where we evaluate the resulting bounds.

\vskip.2cm
\noindent{\bf 3.} \emph{The derivative reaching a wall coefficient.}
For the levels $h$ of~\eqref{eq:lower-transfer} set $\beta_h=1/2+(h-1)/3$. The free bound just proved controls $\ehat F_h$ by $C\widetilde v^{\beta_h}$ at $\widetilde v=2+v$ when $h\geq n-2$. We descend through the lower levels. Let $D$ be the maximum of one and all the normalized norms $\widetilde v^{-\beta_h}\|\ehat F_h\|$ at free times up to the observation. Then $\|\ehat f_i\|\lesssim1+D$ by~\autoref{lem:free-normal-jets} since $\beta_1=1/2$.
On a block $t_{\rm d}\leq l_i<2t_{\rm d}$, the terms in the differentiated transfer with the derivative on $f_i^k$ sum to at most $Ct_{\rm d}^{(1+\gamma_{\rm b})/6}(1+D)$, using $\|F(l_i)\|\lesssim t_{\rm d}^{\gamma_{\rm b}/6}$. The terms with the derivative on $F_{h+k}$ cost at most its normalized maximum times
\be
 C t_{\rm d}^{\beta_{h+k}+1/6-k/2}\leq C t_{\rm d}^{\beta_h},\qquad k\geq1 .
\ee
Sum from a fixed late scale $\widetilde t_*$ to the selected time under consideration. Since every $\beta_h\geq1/2$, the normalized contribution involving $D$ is at most $C\widetilde t_*^{-(2-\gamma_{\rm b})/6}D$. The other terms use only strictly higher levels. Descending through the finitely many levels gives $D\leq C(\widetilde t_*)+C \widetilde t_*^{-(2-\gamma_{\rm b})/6}D$, with the second constant independent of $\widetilde t_*$. We absorb this term. Thus $\|\ehat C_i\|\lesssim\sqrt{\widetilde t_i}$ even if the current exit is unknown. At a complete reflected exit $\|\ehat f_i\|\lesssim1$, which proves the exit estimate by~\eqref{eq:upper-primitive} and the reflection defect. On direct passages the wall integrals are rapidly decreasing.

\vskip.2cm
\noindent{\bf 4.} \emph{The current phase.}
We first bound the incoming height derivative by $C\widetilde t_i$. Subtracting $(l_i-t_0)$ times the velocity identity as in the proof of~\eqref{eq:height-transported}, we bound the derivative of the free term $(l_i-t_0)u_i$ by $C\widetilde t_i$ using~\autoref{lem:free-normal-jets}. For each earlier complete reflection the derivatives of $\log|C_j|$ and $\log\mu(l_j)$ cost respectively $C\sqrt{\widetilde t_j}$ and $C(r_j-l_j)$ by Step~3 and the estimate of $\mu(l_j)^{-1}$ in the proof of~\eqref{eq:height-transported}. The transport bound~\eqref{eq:wall-pair-transport} gives the claimed estimate since
\bse
\be
 \sum_{j<i}\frac{r_j-l_j}{\sqrt{2+r_j}}\leq
 \int_{t_0}^{l_i}\frac{dv}{\sqrt{2+v}}\leq 2\sqrt{\widetilde t_i},
 \qquad
 \sum_{j<i}\sqrt{\frac{\widetilde t_i \widetilde t_j}{2+r_j}}\lesssim q_i\sqrt{\widetilde t_i}.
\ee
The initial term and the transported errors are $\Obig(\widetilde t_i^{2/3})$ as in that proof.

For the part of the current bounce already reached we distinguish two cases.
\bei
\item If the height remains above $\hsub(l_i)/6$ we integrate directly as in~\autoref{prop:observed-fraction}.
\item If the height reaches this threshold, let $X$ be any $\ehat_l$ or any field in $\mathcal D_{A_i,l_i}$. Differentiating~\eqref{eq:partial-frozen-integral} at fixed $v$, we obtain
\be
 XI_i(v)=\lambda_i X f_i
   +2f_i\lambda_i(1-\lambda_i)
   \big(X\log|C_i|-Xu_i/u_i-X(w_{A_i}\cdot\va(l_i))-(v-l_i)Xu_i\big)
   +\Obig_{\nu_*}(\widetilde t_i^{-\nu_*}).
\ee
Here $\|u_i\|\lesssim \widetilde t_i^{-1/2}$ by the entrance geometry, also on an unfinished passage. The factor $f_i$ cancels the division by $u_i$. To estimate the duration term we use
\be
 (v-l_i)u_i=\log|C_i|-\log(-u_i)-w_{A_i}\cdot\va(l_i)-\psi_i(v).
\ee
\eei
\ese
The first two terms cost $\Obig(\ell_i)$ and the height costs $\Obig(\sqrt{\widetilde t_i})$. Both $\lambda_i$ and $\psi_i\lambda_i(1-\lambda_i)$ have uniformly bounded norms. Indeed the corresponding scalar functions are bounded and holomorphic on a fixed strip about the real axis. Their Taylor coefficients there, evaluated on the real axis, have uniform geometric bounds. The homogeneous Gevrey seminorm of $\psi_i$ is small by~\eqref{eq:velocity-shifts}, the polynomial bounds on the duration and $1/u_i$ in Step~2 of~\autoref{prop:observed-fraction}, and the choice of $D_0$. Summing the resulting geometric series proves the assertion. This gives $\|XI_i(v)\|\lesssim\sqrt{\widetilde t_i}$ up to the observation time, with no reference to a future exit.

\vskip.2cm
\noindent{\bf 5.} \emph{The unshifted bounds.}
The algebraic increments at free times are summable by the dyadic bound in~\autoref{lem:impulse-mixed}. At each reflected exit the spatial increment costs at most a constant by Step~3. Thus summing even the norms of these increments gives $\Obig(\qnum)$, recovering the linear estimate in~\eqref{eq:velocity-return-cost}. For $\gamma_{\rm b}>1$ this strictly improves the exponent of $\qnum$ in the bootstrap bound. Inside the last bounce $\|I_i(v)\|\lesssim \widetilde t_i^{-1/2}$, so only the components receiving the spatial derivative term in~\eqref{eq:upper-transfer} incur the additional cost of Step~4. We obtain
\bse
\be
 \max(\|\vS(t)\|,\|\vT(t)\|)\lesssim \qnum(t)+\sqrt{2+t},
\ee
with the square root omitted at free times. By~\eqref{eq:finite-passage}, a bounded number of bounces allows only a bounded observation time, uniformly on histories satisfying the bootstrap bounds. Hence $\qnum(t)$ tends uniformly to infinity on long histories. Using~\eqref{eq:inverse-radius-factor} and $\hcomp(t)<\sqrt t$ we conclude, for fixed $\deltab>0$, that
\be
 \frac{\qnum(t)+\sqrt{2+t}}{\deltab\hder(t)}
 \lesssim_{\deltab}\frac{1}{\sqrt t}+\frac{1}{\qnum(t)}=o(1).\qedhere
\ee
\ese
\end{proof}

\paragraph{A common estimate in spatial dimension $4\leq n\leq 9$.}
We can take $\gamma_{\rm f}=5/6$ in~\autoref{prop:free-signed-test} for every $4\leq n\leq9$ since $\gamma_{\rm b}<2$. With the same hypotheses, ball and radius, we can replace the bound on the sums of $Z_i$ by
\bse
\be
 \sup_{j:\,r_j\leq v}
 \Bigl\|\sum_{i\leq j}u_i\,\ehat\big(\mathcal D_{A_i,l_i}C_i\big)\Bigr\|
 \lesssim (2+v)^{5/6}.
\ee
Indeed, for $W=\ve_d(l_i)$ and $\mathcal D_i=\mathcal D_{A_i,l_i}$ we have
\be
 Z_{i,d}=u_i W(\mathcal D_i C_i)+u_i[\mathcal D_i,W]C_i .
\ee
\ese
By~\eqref{STab-expr} the commutator has coefficients of size $\Obig(\omega_i)$ in the moving frame. Since $\|u_i\|\lesssim \widetilde t_i^{-1/2}$, its contribution after multiplication by $H_i/C_i^2$ is a map on $\Pi Y_i$ of norm $\Obig(\alpha_i \omega_i)$. Its projection vanishes by~\eqref{eq:spatial-impulse-operator} for $n\geq4$. We include this map in $N_i$ in Step~1. In Step~2 we pass from $W$ to the fixed frame by summation by parts, since the two frame matrices are bounded and have bounded total variation. This proves the equivalence in both directions. In particular, a bound $\|\ehat(\mathcal D_i C_i)\|\lesssim \widetilde t_i^{7/6}$ at the completed passages would suffice by~\eqref{eq:weighted-entrances}, even before using cancellations. Step~4 treats the last unfinished passage separately.\par

\begin{corollary}[First spatial derivatives of the solution on an unfinished passage]\label{cor:free-first-line}
Suppose the first signed sum in~\eqref{eq:incoming-signed-test} satisfies the bound of~\autoref{prop:free-signed-test} under its hypotheses, at every observation time, including the old radius at each exit. For $p>\max(2,\gamma_{\rm f})$ and $D_0$ sufficiently large, the left-hand side of the weaker first line of~\eqref{eq:velocity-shifts} is $o((2+t)^p)$ uniformly on histories satisfying the bootstrap bounds at late times. This conclusion requires no estimate of the second supremum in~\eqref{eq:incoming-signed-test}.
\end{corollary}
\begin{proof}
\noindent{\bf 1.} \emph{The components needed inside the passage.}
At every free time the first derivative of $F$ costs $\Obig((2+t)^{\gamma_{\rm f}})$. Step~4 of~\autoref{prop:free-signed-test} gives $\|\ehat I_i(v)\|\lesssim\sqrt{\widetilde t_i}$. Outside the indicated components the spatial term of~\eqref{eq:upper-transfer} vanishes identically, even after differentiation. Since $\|F(l_i)\|\lesssim q_i$ by Step~5, differentiating the algebraic transfer bounds each remaining component of $\ehat F(v)$ by
\be
 C(\widetilde t_i^{\gamma_{\rm f}}+q_i\sqrt{\widetilde t_i})\lesssim \widetilde t_i^{\gamma_{\rm f}}
\ee
by~\eqref{eq:weighted-entrances}. At the entrance, $\|\ehat\vb(l_i)\|\lesssim q_i$ by~\eqref{eq:velocity-free-input}. The tangential equation has only discarded forces. For the normal component we differentiate~\eqref{eq:upper-primitive}, using the uniform bound on $C_i$ from Step~4 of~\autoref{lem:free-normal-jets}, $\|\ehat C_i\|\lesssim\sqrt{\widetilde t_i}$ and $\|I_i(v)\|\lesssim \widetilde t_i^{-1/2}$. Thus $\|\ehat\vb(v)\|\lesssim\sqrt{2+v}$ and integration on $\Mcal_t$ gives $\|\ehat\va(v)\|\lesssim(2+v)^{3/2}$. The unshifted estimates follow from Step~5 of~\autoref{prop:free-signed-test}, the order-zero velocity and frame bounds and the integration of $\del_t\va=\vb$. For the retained components, we bound the homogeneous Gevrey seminorm by separating one derivative.

\vskip.2cm
\noindent{\bf 2.} \emph{Restoring the omitted components at exit.}
On reaching $r_i$, apply the recurrence of Step~2 of~\autoref{prop:free-signed-test} through the reflection just completed. Its last increment uses the incoming data and $Z_i$, with the outgoing derivative as the unknown. The polynomial bound with exponent $p'$ up to the left trace suffices for the weighted terms and the discarded errors. Thus the recovered derivative costs $\Obig((2+r_i)^{\gamma_{\rm f}})$ with the old cutoff. Restriction to the new radius does not increase the old terms, and~\eqref{eq:velocity-full-tail} at the left trace supplies the added orders. If the observation precedes the exit, only Step~1 is used.
\end{proof}

\paragraph{A signed estimate when the wall height first reaches the lower threshold.}
For the unshifted estimates and the energy we sum first derivatives of incoming coefficients wall by wall before taking norms, allowing large individual terms even on an unfinished passage.

\begin{proposition}[A signed test on the incoming coefficients]\label{prop:drop-signed-scalar}
Let $4\leq n\leq9$. Assume the rates~\eqref{eq:rates-ridge}, the radial estimates~\eqref{eq:ann-radial} and the bootstrap hypotheses of~\autoref{lem:free-normal-jets}, with the following reduction in~\eqref{eq:velocity-shifts}. For $\nu=1$ retain $\va,\vb,P-\Id,P^{-1}-\Id$ throughout and, among the shear and torsion components, only the active coefficient from the first time the height decreases to $\hsub(l_i)/6$ until exit. Keep $\nu=0$ and the second line unchanged. At each such first time $v_m$ reached by the solution, assume that
\bel{eq:drop-signed-scalar}
 \max_A\Bigl\|\sum_{\substack{i\leq m\\ A_i=A}}u_i\,\ehat C_i
 \Bigr\|_{G^\infty_{s,z(v_m)|\Kmax(v_m)-1}(\Mcal_{v_m})}
 \leq C q_m .
\ee
Here the sum runs over the passages reaching the indicated height, $u_i=w_{A_i}\cdot\vb(l_i)$, $C_i=C_{A_i}(l_i)$ and $q_i=\qnum(l_i)$. For $p>2$ and $D_0$ sufficiently large, one has the conclusion of~\autoref{cor:free-first-line} for the retained components. Moreover, in the full norm at $z(t)$ on $\Mcal_t$ one has
\be
 \max(\|\vS(t)\|,\|\vT(t)\|)\lesssim \qnum(t)+\sqrt{2+t},
\ee
with the last term omitted at free times.
\end{proposition}
\phantomsection\label{rates:use:16317}
A uniform bound on $\|u_i\,\ehat C_i\|$ at each drop implies~\eqref{eq:drop-signed-scalar} when taken in the full norm. We use only the signed bound through the orders already admitted. The test is imposed on the left trace when a change of cutoff occurs.

\begin{proof}
\noindent{\bf 1.} \emph{The derivatives entering the energy.}
The weight of a shear component other than a wall coefficient contains two distinct symmetry walls. For a torsion component with $i<j$, subtract $w_1$ from its form in~\eqref{eq:slot-weights}. The remainder is
\be
 (\epsilon_k-\epsilon_1)+(\epsilon_{n-1}-\epsilon_i)+(\epsilon_n-\epsilon_j),
\ee
a sum of symmetry walls, empty only for the gravitational coefficient. Thus the argument following~\eqref{eq:velocity-shifts} applies to every such component. The other omitted coefficients have heights at least a fixed multiple of $\hsub$ on the free portions and away from the active wall. Before the indicated drop the active height is at least $\hsub(l_i)/6$ on the reference line labelled $x_*$. Spatial oscillation is rapidly decreasing, and the observation time is polynomial in $\widetilde t_i$ by~\eqref{eq:finite-passage}. These exponential weights still absorb any power in the second line of~\eqref{eq:velocity-shifts}. This proves the auxiliary energy estimate and the bound for derivatives above the cutoff with the shorter list. The discarded terms use only polynomial bounds on the shifted factors and a small homogeneous Gevrey seminorm of $\va$. The first two steps of~\autoref{lem:free-normal-jets}, which estimate the derivatives of the velocity, are therefore unchanged.

\vskip.2cm
\noindent{\bf 2.} \emph{The cost of a single passage.}
At $v_i$ subtract the preceding sum for the same wall, restricted to the new ball and radius. We explain below how to use the full preceding sum if the cutoff has increased. The difference costs at most $Cq_i$ through order $\Kmax(v_i)-1$. Put $\Delta_i=v_i-l_i$. By the decrease in height since the entrance, as in Step~2 of~\autoref{prop:observed-fraction}, and the positive-order bound on $\vb(l_i)$, one has
\bse
\be
 \|u_i^{-1}\|\lesssim\frac{\Delta_i}{\hsub(l_i)},\qquad
 \|\ehat C_i\|\lesssim\frac{q_i\Delta_i}{\hsub(l_i)}
 \lesssim\Delta_i .
\ee
Here we first work through the indicated order. The last inequality uses precisely $q_i\lesssim \widetilde t_i^{1/6}\lesssim\hsub(l_i)$ by~\eqref{eq:weighted-entrances} and~\eqref{eq:rates-ridge}. The evolution equation for the active coefficient transports this estimate from entry to the drop with a rapidly decreasing error.

To justify the subtraction, proceed in chronological order, starting with the empty sum. Step~{\bf 1} gives~\eqref{eq:velocity-full-tail} just before the wall height reaches the lower threshold. The sum above the cutoff for $\ehat C_i$ at entry, evaluated on this ball and at this radius, is therefore bounded by $Ce^{-\delta\Kmax(v_i)}$ plus a rapidly decreasing error, by the evolution equation for the active coefficient. This proves the derivative bound in the full norm. In the corresponding sum for $u_i\ehat C_i$, the terms with all derivatives on $\ehat C_i$ have the same decay. All other terms together cost at most
\be
 C z(v_i) \widetilde t_i^p \Delta_i\lesssim (2+v_i)^{1+p-D_0}.
\ee
\ese
Indeed we split off one derivative in the terms with at least one derivative on $u_i$ and use the estimate for the velocity above the cutoff at entry. The errors are summable over the drops for $D_0>p+2$ by~\eqref{eq:weighted-entrances} and the growth of $K$ in~\eqref{eq:maximum-pointwise-order} and~\eqref{eq:finite-passage}. Thus, at each step, we bound the preceding terms above the current cutoff by summing their contributions above the respective cutoffs at the earlier threshold crossings. The cutoff is nondecreasing. To see the uniformity of the induction, take a fixed late starting time and a common bound $Bq_i$ for the individual truncated products. The sum of the errors proportional to $B$ after this time is at most $B/2$ by increasing the starting time. The earlier finite part is bounded by~\eqref{eq:finite-radius}. Choosing $B$ to cover twice the remaining constants proves the claim. In particular~\eqref{eq:drop-signed-scalar} holds in the full norm with an enlarged constant.

The pointwise bound on $1/C_i$ follows as in Step~{\bf 4} of~\autoref{lem:free-normal-jets}. The spatial derivative term has zero projection onto every wall coefficient, so only the bootstrap free bound $Cq_i^{\gamma_{\rm b}}$ enters this argument at order zero. The homogeneous Gevrey seminorm of $C_i$ is now bounded by $Cz(v_i)\Delta_i$. Hence $\|C_i^{-1}\|\lesssim1$ at the drop and thereafter. Every sufficiently late complete reflection reaches the drop by~\autoref{prop:linear-depth}.

\vskip.2cm
\noindent{\bf 3.} \emph{Summing the derivatives of the wall integrals.}
On the spatial ball $\Mcal_t$ at the Gevrey radius chosen at time $t$, the frame entries and the inverses $1/C_i$ have bounded total variation along the visits to each wall. At order zero this follows from the dyadic estimate in Step~{\bf 4} of~\autoref{lem:free-normal-jets} and the algebraic frame transfer. For the homogeneous Gevrey seminorms it suffices to sum $Cz(l_i)\widetilde t_i^p+Cz(v_i)\Delta_i$ over the visits. Differentiating the leading term $f_i$ of the integral over a complete reflection gives
\be
 \ehat f_i=-\frac{\ehat u_i}{C_i}+\frac{u_i\,\ehat C_i}{C_i^2}.
\ee
The first term costs a constant per visit by the first two steps of~\autoref{lem:free-normal-jets}. For the second we apply summation by parts to~\eqref{eq:drop-signed-scalar}, with multipliers given by $C_i^{-2}$ times the frame entries in $\mathcal D_{A_i,l_i}$. Thus the partial sums of the spatial derivative terms cost $Cq_m$ through passage $m$. In~\eqref{eq:upper-transfer} we sum these increments first. The remaining algebraic increments have summable coefficients $C\|f_i\|$ by~\eqref{eq:weighted-entrances}. Discrete Gronwall gives $\|F\|\lesssim\qnum$ at free times. The frame and coframe transfers have no spatial derivative of the wall integral. Their differentiated increments involving $\ehat f_i$ have bounded-variation multipliers as well, since these are polynomials in the frame entries and $f_i$, with $\sum_i\|f_i\|$ bounded. The same summation followed by Gronwall gives $\|\ehat P,\ehat(P^{-1})\|\lesssim\qnum$ there.

\vskip.2cm
\noindent{\bf 4.} \emph{An observation before exit.}
In the phase calculation of Step~{\bf 4} of~\autoref{prop:free-signed-test}, each previous logarithmic coefficient costs at most $C\Delta_j\leq C(r_j-l_j)$ after one derivative. Thus the incoming height derivative still costs $C\widetilde t_i$. For the current integral $I_i(v)$ the terms containing the derivative of the coefficient cost at most $Cq_i$ since they contain the factor $f_i$. This is bounded by $C\sqrt{\widetilde t_i}$. The same phase calculation therefore gives $\|\ehat I_i\|\lesssim\sqrt{\widetilde t_i}$. Also $\|I_i\ehat C_i\|\lesssim q_i$ since $I_i=\lambda_i f_i$ up to a rapidly decreasing error. Before the drop the forces have rapidly decreasing norms. The frame transfer, the normal equation~\eqref{eq:upper-primitive} and integration of $\del_t\va=\vb$ now give the bounds of Step~{\bf 1} of~\autoref{cor:free-first-line} for the retained variables. The active coefficient costs at most $C\Delta_i$ after one derivative. Finally~\eqref{eq:upper-transfer} gives the stated unshifted estimate, using only the part of the passage up to the current time.
\end{proof}

\paragraph{The pointwise inequality for the nonlinear solution.} For $4\leq n\leq9$, under the hypotheses of~\autoref{cor:free-first-line}, we apply~\eqref{eq:positive-provisional} to the components retained in the first derivative test. In the weaker version of that corollary, Step~{\bf 5} of~\autoref{prop:free-signed-test} bounds the entire norm of each omitted component directly. With the order-zero margins tested separately, this gives $\beta_1=0$ in the pointwise inequality of~\eqref{eq:common-rows}. The auxiliary energy estimated independently in~\autoref{prop:velocity-input} controls the additional spatial derivatives. Thus $\beta_1 E_*$ drops out of~\eqref{eq:common-determinant}. Improving the shifted estimates still requires the incoming bounds of~\autoref{subsec:incoming-derivatives}.

\subsection{Closure of the pointwise and energy estimates}
\label{subsec:cusp-closure}
\label{subsec:project-impulses}
\label{subsec:propagation-null-edge}

\paragraph{Main result.}
Each differentiation in~\eqref{eq:upper-transfer} costs one order. Before it reaches another denominator, the algebraic maps must lower its level by at least $n-3$, and the walls encountered, including both endpoints, must cover $1,\ldots,n-1$ (\autoref{lem:projection-degree}). The intervening factors are small, and the time needed to reach all these walls allows us to decrease the auxiliary radius. We use~\eqref{eq:position-growth} directly or deduce it from~\eqref{eq:strong-ridge-position}.

\begin{theorem}[Pointwise and energy estimates in dimensions $4\leq n\leq9$]\label{thm:cusp-closure}
Let $4\leq n\leq9$ and $1<s<2$. Consider the local vacuum solution $U=(\vS,\vT,\va,\vb,P)$ in the billiard gauge with the initial data, fixed $s$-Gevrey frame and domains of~\autoref{subsec:existence-statement}. Take the rates~\eqref{eq:single-ridge-law}--\eqref{eq:common-switching} with $c_{\rm comp}>0$ sufficiently small, the initial scales~\eqref{eq:balanced-scales} and the uniform initial bounds specified before~\autoref{lem:position-growth}. For sufficiently small fixed $\delta>0$ and all sufficiently large $L$, {impose the conditions of~\autoref{subsec:existence-statement} on the observer, the spatial balls and their spacelike lateral boundary,} the rolling margins~\eqref{eq:rolling-strengthened} and either the choice of thickness~\eqref{eq:strong-ridge-position} or the position bound~\eqref{eq:position-growth} up to the observation time. Then the following conclusions hold uniformly in that time.
\bei
\item One has the pointwise bounds~\eqref{std-rolling-high} {with $\Klow=\Kmax(t)$ as in~\eqref{eq:maximum-pointwise-order}, hence through $\Kmax(t)-1$ for $\vS,\vT,\vb$ and through $\Kmax(t)$ for $\va,P,P^{-1}$,} and the energy estimate~\eqref{std-rolling-en} uniformly in $N$, {with $R_\infty(t)=(2+t)^{-D_0}$ and $R_2(t)=c_2 R_\infty(t)$. One chooses $D_0$ sufficiently large and $0<c_2\leq1$ independently of $L$, as in Steps~{\bf 1} and~{\bf 2} below.} For the shear and torsion components in the first line of~\eqref{std-rolling-zero} the bound is $C\qnum$ at free times and $C(\qnum+\sqrt{2+t})$ during a bounce. The remaining shear and torsion bounds and the bounds for the frame and its inverse in~\eqref{std-rolling-zero} hold throughout the evolution. {In addition, each wall coefficient and each entry of the frame and inverse frame satisfy the total variation bound~\eqref{eq:wall-total-variation-selected} below on every normal line, uniformly in $L$.} The solution extends past every finite endpoint with the stated margins. If these conditions persist, one obtains a development for all $t\geq t_0$.
\item On this reference solution, with the preceding bounds also during a bounce, let $U'$ solve the linearized vacuum equations and constraints with compatible data of initial size $\varepsilon$ as in~\autoref{subsec:linearized-variables-reference}. One obtains both Gevrey estimates of~\autoref{thm:rolling-linear-stability}, {with constants allowed to depend on $L$. For the variation one may take $R_\infty(t)=c(2+t)^{-D-1}/4$ and $R_2(t)=c_2R_\infty(t)$, where $D>D_0$ and $0<c\leq1$ are chosen in Steps~{\bf 1} and~{\bf 7}.} Both relative normal velocity estimates~\eqref{eq:incoming-log-speed} and~\eqref{eq:incoming-linear-speed} follow at sufficiently small polynomial radii.
\eei
\end{theorem}
{In this proof the lower bound on each wall coefficient is provisional. For a fixed margin $\vartheta$ in~\eqref{eq:rolling-strengthened} we need only $e^{-\hstop(t_0)}<\vartheta c_0/2$ for the all-wall alternative. In particular one may freeze $\hstop$ at its value at $t_0$ throughout the proof. A smooth nondecreasing rate constant for all sufficiently late times works as well if its final value satisfies this strict inequality. Indeed the upper bounds in~\eqref{eq:basic-rate-bounds} and the limits in~\eqref{hsub-is-big}--\eqref{eq:triple-bracket-decay} then hold for large times, and~\eqref{eq:triple-entrance} is unchanged.}

\paragraph{The two Gevrey orders.}
The main difficulty is to control the derivatives of the wall coefficients at successive entrances. We first use an auxiliary Gevrey norm to exploit the time between encounters and the number of transfers needed for a spatial derivative to reach another active coefficient. We then return to order $s$, improve the nonlinear bounds separately at free times and during the current passage, and use the linearized energy to treat the first variation.

\begin{proof}[Proof of Theorem~\ref{thm:cusp-closure}]
\noindent{\bf 1.} \emph{Choice of the parameters.}
We take $x_*$ at the endpoint of the interval under consideration as in~\autoref{prop-limit}. We keep this point and the resulting selected times fixed as we vary the observation time within the interval. Write $\widetilde t=2+t$, $\widetilde t_0=2+t_0$, $\widetilde t_i=2+l_i$, $q_i=\qnum(l_i)$, $u_i=w_{A_i}\cdot\vb(l_i)$ and $C_i=C_{A_i}(l_i)$. We choose the parameters in the following order.
\bei
\item \emph{Constants in the energy estimates.} We fix $0<\deltab<1$ and choose $\Xi_{\ve}$ with a fixed margin over the initial frame bounds, uniformly in $L$. This fixes $C_{\rm tr}$ in~\eqref{eq:five-row}. In~\eqref{eq:five-choice} we use $2C_n$ from the estimate following~\eqref{eq:cost-initial-interval} as an upper bound for $C_{\rm lin}$, and choose $\Cen$ with $L_*=1$ and $\gamma_{\rm en}(s-1)<\sigma<(s-1)\log4$, where $1<\gamma_{\rm en}<\log4$ is the exponent of the factorial gain in~\eqref{eq:five-choice}, also requiring $\sigma\Cen>(s-1)(C_{\rm tr}+2)$. Step~2 verifies the upper bounds for $C_{\rm lin}$ and $L_*$ using only the bootstrap bounds at low orders.

\item \emph{Radii for the solution and the variation.} We take $p>4$ in the first line of~\eqref{eq:velocity-shifts}. We choose the scaling exponent $d$ of~\eqref{eq:direct-array} from $p$ as in Step~1 of the proof of~\autoref{prop:velocity-input}, then $D_0>p+6$ sufficiently large there and in~\autoref{lem:last-window}. Put $z(t)=\widetilde t^{-D_0}$. Choose $D>D_0$ sufficiently large for the coefficient estimates in Step~7, which use only the polynomial bounds in Steps~2 and~6 with $\delta\leq1/12$. {For the variation the energy estimate starts at a radius proportional to $\widetilde t^{-D}$. In recovering the pointwise bounds we spend one more factor $\widetilde t^{-1}$ and then restrict both estimates to the radii in the statement.}
\item \emph{Auxiliary Gevrey order and radius.} We use order $s_*$ at radius $\widetilde t^{-\alpha}$ to estimate the successive transfers. Take $s_*=s+B$ with $2D/B<1/6$, and $1/2<\alpha<2/3$. We choose $\delta>0$ so small that
\bel{eq:position-exponents}
 2\delta<1/6,\qquad 2\delta B<D_0-\alpha,\qquad
 2\alpha-1/2+\delta<5/6,\qquad
 \alpha+(s_*+n-2)\delta<(n-2)/2 .
\ee
The first inequality separates the number of orders treated in Step~5 from the scale of the exponential errors in Step~2. The second pays for the change of Gevrey order in Step~5. The third controls the differentiated sums at free times, and the last makes the projected terms summable in Steps~4 and~7. This last inequality is most restrictive at $n=4$, where the right-hand side is one. All the upper bounds on $\delta$ are strictly positive. In particular $B>12D$ and $D>D_0$ give $\delta<(D_0-\alpha)/(2B)<1/24$.
\item \emph{Geometry and size of the initial data.} We now fix the thickness in~\eqref{eq:strong-ridge-position} unless we assume the position bound directly, and finally take $L$ large.
\eei
We denote the full norm $G^\infty_{s_*,\widetilde t^{-\alpha}}$ by $\|\cdot\|_{*,\widetilde t}$. We always use the fixed frame and restrict earlier functions to the ball of observation. This restriction is legitimate by nestedness. The change of Gevrey radius leaves the ball unchanged.

By~\autoref{lem:position-growth}, the ridge margin with~\eqref{eq:strong-ridge-position} gives~\eqref{eq:position-growth} on the whole domain. We explain why the estimates proved with the square-root thickness still apply. The switching times in~\autoref{def:billiard-decomposition}, the radii~\eqref{eq:prescribed-spatial-radius} and $\Kmax$ coincide by~\eqref{eq:common-switching}. For large $y$ the selected thickness dominates $1+\sqrt y/(16n^2)$. Thus the ridge inequality holds also for the square-root choice. Its first wall alternative need not follow, since the height of the chosen wall might exceed the smaller thickness. For the second alternative the bootstrap bound $|C_A|\geq c_0/2$ for every $A$ suffices, {since $e^{-\hstop(t)}\leq e^{-\hstop(t_0)}<\vartheta c_0/2$.} We improve this bound in Steps~{\bf 5} and~{\bf 6}.

\vskip.2cm
\noindent{\bf 2.} \emph{Uniform estimates under the bootstrap rolling bounds.}
To set up the bootstrap, we compute $\hder$ with the square-root rates~\eqref{eq:rates-ridge}. We multiply the amplitudes in~\eqref{std-rolling-high} {at radius $z$ with $\Klow=\Kmax(t)$, keeping the one-order difference above,} by a fixed factor between $1$ and $\min(2,1/\deltab)$. We allow twice the bounds~\eqref{eq:velocity-shifts} with fixed constants. We also impose the compression bounds with $c_{\rm comp}\widetilde t^{1/3}$ and its time derivative, allowing a fixed strict margin. We keep the frame within its prescribed margin, impose $|C_A|\geq c_0/2$ for all walls, and allow $C(\qnum+\sqrt {\widetilde t})$ in the first line of~\eqref{std-rolling-zero}.

These conditions start strictly by the initial bounds and $z(t_0)<R_0/2$. Indeed $\vbtot(t_0)\lesssim L^{-1}$ by compactness of $\va(t_0)/L$, causality and the bound on $Y=-G(\va,\vb)$.

We can use $p'>p+(m_{\rm Sob}+5)(s+D_0)+1$, $m_{\rm Sob}=1+\lfloor n/2\rfloor$, in the second line of~\eqref{eq:velocity-shifts}. Each shift within $K\lesssim \widetilde t$ costs at most $K^s/z$. Initially we need only $\qnum\lesssim \widetilde t$, since the increase in height during each complete bounce is at least $\hsub(l_i)/3$ and the speed is bounded by the bootstrap hypothesis.

\emph{Geometry on the balls.}
The bounds through order two now have polynomial amplitudes, so all relative errors needed for squeezing, even multiplied by any fixed power of $\widetilde t$, tend uniformly to zero as $L$ increases. We apply the uniform argument of~\autoref{prop:strict-compression} with the bootstrap frame bound. Indeed $y\fsub(y)\lesssim \widetilde t$ gives $y\lesssim \widetilde t^{2/3}$ uniformly for large $y$. Choosing $c_{\rm comp}$ sufficiently small at the outset, we obtain from~\eqref{eq:strict-compression} the bounds $\vatot\gtrsim\sqrt {\widetilde t}$ and $t\vbtot\gtrsim \widetilde t^{1/3}$, which strictly improve both bootstrap compression inequalities. This argument uses only the interval up to a first loss. It gives $\rho^2\asymp \widetilde t$ and $1/8<Y<2$ on the whole ball, using the initial bounds on $\rho^2/\widetilde t$ and $Y$. By the spatial fluctuation estimate~\eqref{equa-KDJ39} and the prescribed radius~\eqref{eq:prescribed-spatial-radius}, the oscillations of $\va,\vb$ are exponentially small in $\widetilde t^{1/6}$. Since $\rho^2=-G(\va,\va)\asymp \widetilde t$ and $|\va|\lesssim \widetilde t$, the same holds for $\va_{\rm tot}^{\text{unit}}/\rho^{2\delta}=\vatot/\rho^{1+2\delta}$. Thus for some $\kappa_0>0$ we have
\bse
\be
  \sup_{x\in\Mcal_t}
  \Bigl|\frac{\va_{\rm tot}^{\text{unit}}(t,x)}{\rho(t,x)^{2\delta}}
       -\frac{\va_{\rm tot}^{\text{unit}}(t,x_*)}{\rho(t,x_*)^{2\delta}}\Bigr|
  \leq C e^{-\kappa_0\widetilde t^{1/6}} .
\ee
Thus even a check of~\eqref{eq:position-growth} at $x_*$ alone gives $\vatot\lesssim \widetilde t^{1/2+\delta}$ throughout the ball, which suffices below. A fixed margin at $x_*$ preserves the constant one in~\eqref{eq:position-growth} for large $L$. By causality we obtain
\be
 \widetilde t^{-1/2-\delta}\lesssim\vbtot\lesssim \widetilde t^{-1/2+\delta}.
\ee
Indeed $(\vatot-|\va|)\vbtot\leq Y\leq 2\vatot\vbtot$ and $\vatot-|\va|=\rho^2/(\vatot+|\va|)$ in Euclidean component norms.

The same spatial comparison transfers the inequalities with a margin in~\eqref{eq:rolling-strengthened} from $x_*$ to the whole ball, with any fixed $\vartheta'$ satisfying $\vartheta<\vartheta'<1$. Indeed the first derivative bounds give exponentially small oscillations also for $C_A$ and $\fsub(\vatot)$. The slack gained by replacing $\vartheta$ by $\vartheta'$ dominates these oscillations since $\del_t\hcomp$, $e^{-\hstop}$ and $\fsub(\vatot)$ have polynomial lower bounds by~\eqref{eq:single-ridge-law}--\eqref{eq:common-switching}. The derivative of the selected thickness is bounded and the second wall alternative holds with a strict margin. For the unscaled sign condition we start with positive heights and exclude a first zero by~\eqref{eq:wall-height-sufficient}, since $e^{\hstop}\vbtot\lesssim(\log t)\widetilde t^{-1/2+\delta}=o(1)$ uniformly as $L$ increases. These comparisons can all be made up to a first contact.

\emph{Compression and the energy growth constant.}
Put $\widetilde t_{\rm K}=2+t_{2q}$ for the current Kasner start. During the epoch and its following bounce, pairing the velocity equation with the timelike vector $V+R_AV$ of~\autoref{prop:finite-passage} eliminates the active force. The integrated error is exponentially small in $\widetilde t_{\rm K}^{1/6}$, uniformly up to the observation time. Thus $\vbtot\asymp\vbtot(t_{2q},x_*)$ on the reference line. Integrating $\del_t\vatot=\vbtot$, and writing $h(t)=\int_{t_0}^t\sup_{\Mcal_u}\vbtot\,du$, we obtain
\bel{eq:position-passage}
 (\widetilde t-\widetilde t_{\rm K})\widetilde t_{\rm K}^{-1/2-\delta}\lesssim \widetilde t^{1/2+\delta},\qquad
 \widetilde t\lesssim \widetilde t_{\rm K}^{(1/2+\delta)/(1/2-\delta)},\qquad
 h(t)\lesssim \widetilde t^{1/2+\delta}=o(\widetilde t_{\rm K}).
\ee
For $\delta\leq1/12$ we have $\widetilde t\lesssim \widetilde t_{\rm K}^{7/5}$ and $a_*(t)+h(t)\lesssim \widetilde t_{\rm K}^{49/60}$. In particular $h(t)\leq\deltab t_{2q}$ for large $L$, and $a_*(t)+h(t)+\log^+(1/r)=o(K)$, since $\log^+(1/r)=\Obig(\widetilde t^{1/6})$ by~\eqref{eq:prescribed-spatial-radius}. At an exit we use $\widetilde t_{\rm K}$ and $K$ from the left. In~\eqref{eq:cost-initial-interval}, $M\leq1$, $\inf_{\Mcal_t}\vbtot\gtrsim \widetilde t^{-2/3}$ by the improved compression bound above, and $\Phi_{2,0}$ grows at most polynomially. Thus $D(t)=o_L(1)$ uniformly for $t\geq t_0$ in the bootstrap interval. This gives~\eqref{eq:energy-scale-small} with constant one and $C_{\rm lin}\leq2C_n$ independently of the cutoff.

\emph{Incoming speeds.} We need a lower bound before the exit is known. The estimate for the normal energy will then remain available even where the normal velocity vanishes.
The preceding initial and bootstrap bounds give all the inputs of~\autoref{cor:uniform-entry}, with no separate hypothesis on the incoming speed. At any entrance $l_i$ reached by the solution after $s_i=t_{2q}$, its proof gives $\vatot(s_i,x_*)\gtrsim\max(\widetilde t_{\rm K}^{1/2},\widetilde t_i^{1/3})$. Since $l_i-s_i\leq \widetilde t_i$, the lower bound~\eqref{eq:uniform-entry}, together with $\widetilde t_i\lesssim \widetilde t_{\rm K}^{7/5}$, yields
\be
 -w_{A_i}\cdot\vb(v)\gtrsim\max(\widetilde t_i^{-5/6},\widetilde t_{\rm K}^{1/4}/\widetilde t_i),\quad
 |u_i|^{-1}\lesssim\min(\widetilde t_i^{5/6},\widetilde t_{\rm K}^{5/4}),\qquad s_i\leq v\leq l_i.
\ee
\ese
Here $\widetilde t_i/\widetilde t_{\rm K}^{1/4}\lesssim \widetilde t_{\rm K}^{23/20}\leq \widetilde t_{\rm K}^{5/4}$. The spatial oscillation is exponentially small, so the comparisons are valid on the whole ball. {For the thicknesses in~\eqref{eq:strong-ridge-position} we have in fact $|u_i|^{-1}\lesssim\widetilde t_i^{1/2+3\delta}$ by~\eqref{eq:uniform-entry}. Indeed $1-\gamma^2/(1+\gamma)<1/2+3\delta$ in the power case, and $\Lambda(l_i)^{3\beta/2}=o(\widetilde t_i^{3\delta})$ in the logarithmic case. We retain the weaker bound to cover also the direct assumption~\eqref{eq:position-growth}.} From the entrance up to the current time in the bounce, put $u=w_{A_i}\cdot\vb$ and $\mu^2=u^2+4C_{A_i}^2e^{-2w_{A_i}\cdot\va}$. The normal energy identity gives
\be
 \del_t\mu^2=2u(\del_t u-4C_{A_i}^2e^{-2w_{A_i}\cdot\va})+8C_{A_i}(\del_t C_{A_i})e^{-2w_{A_i}\cdot\va}.
\ee
Both terms contain a discarded factor. Since the time elapsed since the entrance is bounded by a polynomial, their integrals are $\Obig(e^{-\kappa_0\widetilde t_i^{1/6}})$ for some $\kappa_0>0$. Thus $\mu^2(v)\geq u_i^2-\Obig(e^{-\kappa_0\widetilde t_i^{1/6}})\gtrsim \widetilde t_i^{-5/3}$, without requiring an exit or dividing by $u(v)$ at the turn. On a completed passage the entrance height and the same error bounds imply the smallness conditions~\eqref{eq:normal-passage-test}. Thus~\autoref{prop:linear-depth} gives a positive outgoing speed of at least inverse polynomial size. {In particular a complete passage has an incoming and an outgoing branch. At any zero of $u$ on the reference line, $\del_t u=\mu^2+w_{A_i}\cdot\term^{\neq A_i}_2>0$. Thus there is at most one turn, and there is exactly one on a complete passage. Moreover at a turn $w_{A_i}\cdot\va=\log(2|C_{A_i}|/\mu)=\Obig(\log\widetilde t_i)$. This last assertion needs no exit.}

\emph{Energy and the additional derivatives.}
On each finite bootstrap interval we take $N'\geq\sup K+m_{\rm Sob}+6$ and start the auxiliary energy of~\autoref{prop:velocity-input} at $t_*=t_0$, with $c=1$ in the weights $W_j$. At $e^\sigma z(t_0)<R_0/2$, each fixed shift of the initial fields costs at most $CL$, and the sum over spatial derivatives of $\va$ of order at least one is $\Obig(L e^\sigma z(t_0))$. In the exponential series we keep the undifferentiated value outside the sum. The factors $u_{ij},v_{ij}$ of~\eqref{eq:direct-array} are initially at most one, as are the exponential weights in the orthonormal connection. With $O(t_0)=\Id$, the initial auxiliary energy is thus polynomial in $\widetilde t_0$, uniformly in its truncation $N'$. For $C_{\rm tr}(s-1)/\Cen<\mu_0<\gamma_{\rm en}(s-1)$ this starts the bound $\widetilde E_{N'}\leq e^{\mu_0 K}$. At this common radius, splitting off one derivative in~\eqref{eq:velocity-shifts} bounds the positive orders for each component $f$ through $K_f$ by $Cz\widetilde t^p$. This replaces the radius gap used for the lower orders in~\autoref{prop:five-energy}. In $\ehat Z$ the second derivatives of $O,M,\va$ carry a factor at most $e^{-\hsub}$, which absorbs the power $\widetilde t^{p'}$. As in~\autoref{prop:velocity-input}, we thus have
\be
 \sum_{j=0}^{K-2}[\ehat Z]_{j,z}\leq C \widetilde t^{p_1},\qquad
 \sum_{j=1}^{K-1}[Z]_{j,z}\leq C z \widetilde t^{p_1},
\ee
where $p_1$ is independent of $d,D_0$. We take $d>p_1+3$, which fixes $p_0$, and $D_0>p_1+p_0+3$ in Step~1. This gives~\eqref{eq:direct-low}.

At a jump the additional spatial derivatives of $O$ cost at most $C\widetilde te^{-\kappa_0K_-}$ by the left trace estimate of~\autoref{prop:five-energy}. The sum is finite since $\widetilde t\lesssim K_-^{7/5}$ and the old cutoffs $K_-$ are distinct integers. Steps~3 and~4 of that proof now give $\widetilde E_{N'}\lesssim \widetilde t^m e^{C_{\rm tr}h}$, a strict improvement since $h+\log t=o(K)$ even at the old cutoff. In this application each component allowed to grow like $\sqrt {\widetilde t}$ during a bounce has a multiplier at most $e^{-2\hsub}$ in the orthonormal shear or connection by~\eqref{eq:derivative-walls}, since $n\geq4$.

We record the extra shifts in the recovery of $U$. For any \emph{fixed} $\nu\geq0$, take $N'\geq j+\nu+m_{\rm Sob}+1$ and large enough for the energy argument on the finite interval. In Step~2 of~\autoref{prop:velocity-input} the recovery costs one derivative and Sobolev embedding costs $m_{\rm Sob}$. Since $c=1$, for $j+\nu\geq K$ we obtain
\be
 [\ehat^\nu U]_{j,z}\leq C_\nu \widetilde t^{m_\nu}r^{-n/2}(1+j)^{s(m_{\rm Sob}+\nu+1)}
   \max_{i<k}V_{ik}\,\exp\big((C_{\rm tr}+2)h-\sigma j\big).
\ee
Here $\log\max V_{ik}\lesssim L=o(K)$ by $K\gtrsim \widetilde t_{\rm K}\geq \widetilde t_0\asymp L^2$. Thus the sum starting at total order $K$ is $\Obig(e^{-\kappa_0K})$ for some $\kappa_0>0$, also at the old trace. Below the cutoff each fixed shift costs at most a polynomial. The estimates are uniform in $N'$, so we let $N'\to\infty$ by monotone convergence before using the full norms. We need shifts through five for the errors below. The five contributions to the energy in~\eqref{eq:rolling-Gevrey-energy-correct} now cost at most $C\widetilde t^m e^{2a_*}$ in the full norm at $z$. Indeed each exponent in the norm is at most $2\vatot$ by causality, its homogeneous Gevrey seminorm is $\Obig(z \widetilde t^p)$, and the unweighted factors use at most one shift. By bounded volume, $\Cen>2$ and $a_*\gtrsim\sqrt {\widetilde t}$, this proves~\eqref{std-rolling-en} at $R_2\leq z$ for any fixed positive prefactor and sufficiently large $L$.

{In particular, at a change of cutoff let $K_{f,-}$ and $K_{f,+}$ denote the two values for the same component in~\eqref{eq:velocity-shifts}. Every new term satisfies $K_{f,-}<j+\nu\leq K_{f,+}$ and hence $j+\nu\geq K_-$, also for $\vS,\vT,\vb$. We apply the preceding tail estimate on the left with this $K_-$ and pass to the switching slice by continuity at each finite order. Its sum bounds the entire increment independently of $K_+-K_-$. No estimate through $K_{f,+}$ on the preceding interval has been used.}

\emph{Errors in the formulas at completed exits.}
We use the velocity reflection, the displacement formula of~\autoref{prop:single-wall-endpoints} and the transfer~\eqref{eq:upper-transfer} at every completed exit $r_i$, replacing $I_i(r_i)$ by $f_i=-u_i/C_i$. Their errors, with up to two spatial derivatives, are $\Obig(e^{-\kappa_0\widetilde t_i^{1/6}})$ at $z(r_i)$, decreasing $\kappa_0$ if necessary. Indeed every discarded term contains an inactive or subdominant bracket and at most two spatial derivatives. The primitive~\eqref{eq:upper-primitive} requires one more derivative when inserted in $\mathcal D_i=\mathcal D_{A_i,l_i}$. The endpoint potentials are exponentially small and the normal velocity defect is obtained by dividing the difference of the squared speeds by the outgoing speed minus the incoming one. To check the inverse costs, note that $\qnum\lesssim \widetilde t$ gives $\hder\lesssim \widetilde t^{5/3}$. Thus the terms of order at least one in the Gevrey norm of $\mu^2=(w_{A_i}\cdot\vb)^2+4C_{A_i}^2e^{-2w_{A_i}\cdot\va}$ at $z$ sum to at most $Cz\widetilde t^{p+10/3}=o(\widetilde t_i^{-5/3})$ by our choice of $D_0$. Thus even at the turn the series for the square root and the inverse cost only powers of $\widetilde t$. We apply the same estimates to $\del_t\mu$ and $\del_t X-\mu$ for the displacement, including the endpoint corrections. We make the substitution in both terms of the transfer at order $s$ before changing the weights. This way the error in the algebraic exponential multiplies only polynomially bounded incoming fields. We split free segments at dyadic endpoints and use the same error bound with the starting time of each piece.

To pass from order $s$ at radius $c\widetilde t^{-D}$ to the auxiliary norm at time $t$, we use the following estimate for $0<c\leq1$
\bel{eq:auxiliary-weight-cost}
 \sup_{k\geq0}\frac{\widetilde t^{(D-\alpha)k}}{c^k(k!)^B}
 \leq\exp\big(Bc^{-1/B}\widetilde t^{(D-\alpha)/B}\big).
\ee
We take the $B$-th root and sum the exponential series. For the reference we use $c=1$ and $D_0$ in place of $D$. Since $2+r_i\lesssim \widetilde t_i^2$ and $2D/B<1/6$, the errors remain exponentially small at their times of insertion. Their sum with any fixed polynomial weight is $o_L(1)$, by the preliminary count. We have used only the bootstrap bounds through $K$ in this argument.

\vskip.2cm
\noindent{\bf 3.} \emph{Normal velocities and separation of the times.}
We count entrances on a time interval of scale $H$ and estimate the time available before their contributions can reach a later active coefficient. We use the short interval count in Step~2 of~\autoref{lem:weighted-entrances}. Its proof is uniform here by Step~2 above. In particular the radial comparisons, the lower bounds for the incoming speeds and the errors in unfolding the successive reflections are uniform from $t_0$ onwards. For $H\geq \widetilde t_0$ we obtain
\bse
\bel{eq:position-count}
 \#\{i:H\leq \widetilde t_i<2H\}\leq C H^\delta,\qquad
 \sum_{\widetilde t_i\geq H}\widetilde t_i^{-1/2}\lesssim H^{-1/2+\delta}.
\ee
Indeed we cover the block by $\Obig(H^\delta)$ intervals of length comparable to $H^{1-\delta}$ by~\eqref{eq:position-growth}, including at most two crossing passages per interval. Summing over dyadic blocks gives the second bound and $\qnum(t)\lesssim \widetilde t^\delta$.

The wall normal has bounded norm relative to $\va^{\text{unit}}$ at entry since its normalized height is $\Obig(\widetilde t_i^{-1/3})$. By causality and $-G(\va^{\text{unit}},\vb)=Y/\rho$ we obtain $|u_i|\lesssim \widetilde t_i^{-1/2}$.

The proof of~\autoref{lem:free-normal-jets} gives the following uniform bounds with the auxiliary weights
\be
 \|\ehat u_i\|_\infty\lesssim1,\qquad
 \|\ehat\ehat u_i\|_{*,\widetilde t_i}\lesssim\sqrt{\widetilde t_i},\qquad
 \|u_i\|_{*,\widetilde t_i}\lesssim \widetilde t_i^{-1/2}.
\ee
We spell out the uniformity at the initial scale. For $X=\ehat_l\vb$, the differentiated Hamiltonian constraint makes $G(\vb,X)$ exponentially small at free times. The reflection law for $X$ and the bootstrap polynomial bounds give summable increments of $G(X,X)$. On a complete reflection the displacement formula gives
\be
 G(\va,X)(r_i)-G(\va,X)(l_i)
   =-\log\big(|C_i|/\mu(l_i)\big)\,\ehat_l u_i+\Obig(e^{-\kappa_0\widetilde t_i^{1/6}}).
\ee
\ese
Indeed the flight term is $(r_i-l_i)G(\vb,X)(l_i)$. The free contributions are summable by Step~2. Since $|G(\va,X)(t_0)|\lesssim L$, the maximum $M$ of the absolute normal derivatives through any finite list of entrances satisfies
\bse
\be
 M\leq C+CM\sum_i \widetilde t_i^{-1/2}\log \widetilde t_i .
\ee
Here we used $|X|_{\va^{\text{unit}}}^2=G(X,X)+2G(\va,X)^2/\rho^2$ and $\rho(l_j)\gtrsim\sqrt{\widetilde t_i}$ for $i\le j$. The sum is $\Obig(\widetilde t_0^{-1/2+\delta}\log \widetilde t_0)$ and is absorbed.

For the second derivative we use the whole ordered product~\eqref{eq:rolling-whole-transport} on each inserted error. The sum of the distances at the minima is bounded by the same sum, by~\autoref{prop:linear-depth}. For a vector inserted at $v$ the cost in the normal component at $l_i$ is at most $C\rho(l_i)/\rho(v)$ in the norm at $v$. Conversion at $v$ costs a polynomial, absorbed by Step~2, and is uniform at $t_0$ by compactness of $\va(t_0)/L$. The reflection matrices are spatially constant at the fixed times, so the estimate sums with the decreasing auxiliary weights. Finally the terms of orders zero, one and higher of $u_i$ cost respectively $C\widetilde t_i^{-1/2}$, $C\widetilde t_i^{-\alpha}$ and $C\widetilde t_i^{1/2-2\alpha}$.

If the restriction of the projection $\pi_j \mathcal P_{ji}$ to a component of the spatial derivative term at $i<j$ is not identically zero as a polynomial, we have
\bel{eq:position-delay}
 \log(\widetilde t_j/\widetilde t_i)\gtrsim \widetilde t_i^{-\delta},\qquad
 \|\ehat f\|_{*,\widetilde t_j}\lesssim \widetilde t_i^{\alpha+s_*\delta}\|f\|_{*,\widetilde t_i}.
\ee
\ese
Indeed $2\va_{\rm tot}^{\text{unit}}(\va_{\rm tot}^{\text{unit}}-(\va^{\text{unit}})^n)\geq1$ and the first $n-1$ normalized heights sum to $\va_{\rm tot}^{\text{unit}}-(\va^{\text{unit}})^n$. At $l_i$ one of them is at least $c\widetilde t_i^{-\delta}$. This cannot be the entrance wall.

By~\autoref{lem:projection-degree} it is reached later, by $l_j$, at normalized height $\Obig(\widetilde t_i^{-1/3})$ or less. The distance to the wall is $1$-Lipschitz. Thus the hyperbolic length is at least $c' \widetilde t_i^{-\delta}$ and at most $\log(\rho(l_j)/\rho(l_i))\lesssim\log(\widetilde t_j/\widetilde t_i)$ by~\eqref{eq:rolling-hyperbolic-length} and $\del_t\rho^2=2Y$. For the derivative we take the supremum of $\widetilde t_i^\alpha(k+1)^{s_*}(\widetilde t_i/\widetilde t_j)^{\alpha k}$. The same estimate holds at any fixed fraction of both auxiliary radii.

\vskip.2cm
\noindent{\bf 4.} \emph{The inverse wall coefficients at successive entrances.}
We project onto the active coefficient before taking norms. This eliminates the terms that cannot affect it and supplies a small factor for each intervening transfer in the remaining terms. We prove
\bse
\bel{eq:auxiliary-entrances}
 \|C_i^{-1}\|_{*,\widetilde t_i}+\|P(l_i)-\Id,P^{-1}(l_i)-\Id\|_{*,\widetilde t_i}\leq C,\qquad
 \|f_i\|_{*,\widetilde t_i}\lesssim \widetilde t_i^{-1/2}.
\ee
We argue by induction with a fixed bound on the inverse wall coefficients and both frame matrices larger than twice the initial bound. Let $F$ consist of $\vS,\vT$ and the two full frame matrices, including their unit diagonals. In this step $\mathcal P_{ji}$ denotes the algebraic product in~\eqref{eq:intervening-ordered} with $f_k$ in place of $I_k$, and $\mathcal P_{j0}$ includes all earlier reflections. Projecting the iterated transfer~\eqref{eq:upper-transfer} before estimating it gives
\be
 C_j=\pi_j \mathcal P_{j0}F(t_0)+\sum_{i<j}\pi_j \mathcal P_{ji}\mathcal D_i f_i
       +\sum_{v\leq l_j}\pi_j \mathcal P_{j,v}E_v .
\ee
Here $\mathcal P_{j,v}$ is the algebraic product after the insertion of the error $E_v$ of Step~2 at $v$. The frame obeys the corresponding formula without spatial derivatives of the wall integrals. By the induction hypothesis and Step~3, $\|f_k\|_{*,\widetilde t_k}\lesssim \widetilde t_k^{-1/2}$ for $k<j$.

These algebraic maps act on $F$. For the velocity we used the entire ordered product of reflections on each inserted error in Step~3. Here each algebraic product differs from the identity by $o_L(1)$ in the norm at $\widetilde t_j$, since the sum of the norms of its factors minus the identity is $\Obig(\widetilde t_0^{-1/2+\delta})$. Over $i<k<j$ the sum of the norms of the wall integrals is $\Obig(\widetilde t_i^{-1/2+\delta})$.

By~\autoref{lem:projection-degree}, restricted to each output component of $\mathcal D_i$, we have
\be
 \|\pi_j \mathcal P_{ji}\|_{*,\widetilde t_j}\lesssim \widetilde t_i^{-(n-3)(1/2-\delta)} .
\ee
\ese
Indeed every surviving monomial in the component associated with $\ve_l$ has degree $n-3+n-l\geq n-3$ in the intervening integrals. We omit identically zero projections before differentiating $f_i$. In each of the other components we apply~\eqref{eq:position-delay} to $f_i$ with the bounded incoming frame. Including the number of entrances from~\eqref{eq:position-count} gives
\bse
\bel{eq:auxiliary-projection}
 \sum_{\substack{i<j\\ H\leq \widetilde t_i<2H}}
 \|\pi_j\mathcal P_{ji}\mathcal D_i f_i\|_{*,\widetilde t_j}
 \lesssim H^{\alpha+s_*\delta-(n-2)(1/2-\delta)} .
\ee
The four factors in~\eqref{eq:auxiliary-projection} have distinct origins.
\bei
\item The count of entrances in~\eqref{eq:position-count} contributes $H^\delta$.
\item The time separation in~\eqref{eq:position-delay} allows one spatial derivative at cost $H^{\alpha+s_*\delta}$.
\item The estimate for $f_i$ at its entrance supplies $H^{-1/2}$.
\item Projection onto the active coefficient requires at least $n-3$ intervening factors. Their sums supply $H^{-(n-3)(1/2-\delta)}$.
\eei
{The exponent is $\alpha+(s_*+2)\delta-1<0$ at $n=4$ and decreases by $1/2-\delta$ with each additional dimension. Denoting its negative by $\varepsilon>0$, we bound the dyadic sum by $C\widetilde t_0^{-\varepsilon}/(1-2^{-\varepsilon})$, uniformly in $j$.} Together with the algebraic transfer of the initial fields and the errors of Step~2 this gives
\be
 \|C_j-C_{A_j}(t_0)\|_{*,\widetilde t_j}+\|P(l_j)-P(t_0),P^{-1}(l_j)-P^{-1}(t_0)\|_{*,\widetilde t_j}=o_L(1).
\ee
In particular $|C_j|\geq c_0-o_L(1)$ and the sum over terms with at least one spatial derivative of $C_j$ is $\Obig(\widetilde t_j^{-\alpha})+o_L(1)$ by the initial bound at $R_0$. To see that the inverse is controlled without assuming its regularity, truncate the auxiliary norm at $N$. Applying the ordered product rule to $C_j C_j^{-1}=1$ we get
\be
 \|C_j^{-1}\|_{*,\widetilde t_j|N}
 \leq\frac{1}{\inf |C_j|}\Big(1+
 \|C_j\|_{\dot G^\infty_{s_*,\widetilde t_j^{-\alpha}|N}}\|C_j^{-1}\|_{*,\widetilde t_j|N}\Big).
\ee
\ese
Absorption and passage to the supremum over $N$ improve the induction bound. The same calculation with empty sums covers the first entrance. No exit at $j$ is required.

\vskip.2cm
\noindent{\bf 5.} \emph{Return to the pointwise radius and the free estimates.}
\bse
Norms without a star now refer to order $s$ and radius $z$ at the indicated time. The threshold $J(t)$ of~\autoref{lem:last-window} separates two estimates within the range of derivatives. The cutoff for the pointwise bounds remains $\Kmax(t)$.
\bei
\item \emph{Orders $k<J(t)$.} For $0\leq\nu\leq2$ we compare the weights at the two Gevrey orders and obtain
\be
 \frac{z(t)^k((k+\nu)!)^{s_*}}{(k!)^s \widetilde t^{-\alpha(k+\nu)}}
 \leq C \widetilde t^{\nu\alpha}(k+2)^{\nu s_*}(k!)^B \widetilde t^{-(D_0-\alpha)k}
 \lesssim \widetilde t^{\nu\alpha}.
\ee
Indeed $J(t)\leq \widetilde t^{2\delta}$ for large $L$, so $(k!)^B\leq \widetilde t^{2\delta Bk}$ and~\eqref{eq:position-exponents} leaves the factor $\widetilde t^{-k(D_0-\alpha-2\delta B)}$. Even after multiplication by $(k+2)^{\nu s_*}$ its sum is uniformly bounded.
\item \emph{Orders $k\geq J(t)$.} We use the proof of~\autoref{lem:last-window} with prefactor one. Its short interval count follows from Step~3 and the fixed shifts and discarded terms from Step~2. {Indeed, with $y=\va_{\rm tot}^{\text{unit}}(t)$ and the short interval constant $d$ of~\autoref{lem:last-window}, the left endpoint $w=t-d(2+t)/(1+y)$ satisfies $\log(z(w)/z(t))=-D_0\log(1-d/(1+y))\geq dD_0/(1+y)=\theta_0$ if $w\geq t_0$. Otherwise the same weights are available at $t_0$ since $e^{\theta_0}z(t)<R_0/2$ uniformly for large $L$.} More explicitly, on the bounded number of selected portions the weight $\exp(\theta\min(k,J(t)))$ costs at most $\exp(C(\log t)^2)$, absorbed on the discarded terms. The unweighted positive sums are $\Obig(z \widetilde t^p)$, so interpolation as in Step~2 of that lemma retains a fixed fraction of $\theta_0$ through those portions. Thus the sum over $k\geq J(t)$ decays faster than any inverse power of $\widetilde t$, even after the fixed shifts.
\eei
Combining the two ranges, we obtain
\bel{eq:position-shifts}
 \|\ehat^\nu C_i\|+\|\ehat^\nu(P-\Id,P^{-1}-\Id)(l_i)\|\lesssim \widetilde t_i^{\nu\alpha},
 \qquad
 \|\ehat^\nu u_i\|\lesssim \widetilde t_i^{\nu\alpha-1/2}.
\ee
In particular $\|\ehat(\mathcal D_i C_i)\|\lesssim \widetilde t_i^{2\alpha}$. Including the factor $u_i$ and summing gives $\Obig(\widetilde t^{2\alpha-1/2+\delta})$, strictly below the power $5/6$ in the test following~\autoref{prop:free-signed-test}.

At Gevrey order $s$ the homogeneous seminorm of $C_i$ is $\Obig(z(l_i) \widetilde t_i^\alpha)$, so the estimate for the inverse of Step~4 applies at this radius as well. By~\eqref{eq:position-shifts}, the first and second derivatives of $f_i$ cost $C\widetilde t_i^{\alpha-1/2}$ and $C\widetilde t_i^{2\alpha-1/2}$. Summing~\eqref{eq:upper-transfer} without projection gives $\|F\|\lesssim \widetilde t^{\alpha-1/2+\delta}$ at free times, since $\sum_i\|f_i\|$ is bounded. We differentiate the transfer once and propagate by the undifferentiated algebraic maps. Up to the errors of Step~2 the two insertions are
\be
 e^{f_i L_i}L_i F(l_i)\,\ehat f_i,\qquad
 \ehat(\mathcal D_i f_i).
\ee
\ese
Their respective costs on a dyadic block are $CH^{2\alpha-1+2\delta}$ and $CH^{2\alpha-1/2+\delta}$. For the projection onto $C_j$ the second cost gains $H^{-(n-3)(1/2-\delta)}$ as in Step~4. Even at $n=4$ the two projected exponents are at most $2\alpha-1+2\delta<1/3+\delta<1/2$. Thus $\|\ehat C_j\|\lesssim\sqrt{\widetilde t_j}$ and at every free time $\|\ehat F\|\lesssim \widetilde t^{5/6}$.

The zeroth term of $\ehat u_i$ is bounded by Step~3 and the sum of the remaining terms is at most $Cz(l_i) \widetilde t_i^{2\alpha-1/2}$. Since $\|u_i\|\lesssim \widetilde t_i^{-1/2}$, the quotient rule now gives $\|\ehat f_i\|\lesssim1$.

A second summation yields $\|F\|\lesssim \qnum$ at free times. Outside the first line of~\eqref{std-rolling-zero}, including all dominant coefficients for $n\geq4$, the increments apart from the errors are algebraic and cost $\Obig(q_i \widetilde t_i^{-1/2})$. Their sum is $o_L(1)$ by~\eqref{eq:position-count}.

\vskip.2cm
\noindent{\bf 6.} \emph{Bounds during a bounce and improvement of the rolling bounds.}
The estimates at free times do not yet control the solution within a bounce. We use only the incoming data and the portion of the passage already observed.
We make explicit why the first derivative exponent can be fixed before $D_0$. Write $z_i=w_{A_i}\cdot\va(l_i)$ in this step. We have
\bse
\be
 \|\ehat z_i\|\lesssim \widetilde t_i,\qquad \|\ehat\ehat z_i\|\lesssim \widetilde t_i^3 .
\ee
We subtract $(l_i-t_0)$ times the velocity formula from the position formula in~\autoref{prop:joined} and pair with $w_{A_i}$. The first derivative of the flight term costs $C\widetilde t_i$ by Step~5. Its second derivative costs at most $C\widetilde t_i^{3/2}$ by the whole product argument of Step~3, now at order $s$ and radius $z(l_i)$. For each earlier displacement the derivatives of $\log(|C_k|/\mu(l_k))$ cost $C(\widetilde t_k^{1/2}+\widetilde t_k^{5/6})$ and $C(\widetilde t_k^{2\alpha}+\widetilde t_k^{5/3})$, respectively. Here $\mu(l_k)=-u_k$ up to the errors of Step~2, with $|u_k|^{-1}\lesssim \widetilde t_k^{5/6}$. The transport factor is at most $C\sqrt{\widetilde t_i/\widetilde t_k}$ by~\eqref{eq:wall-pair-transport}. Summing by~\eqref{eq:position-count} costs at most $C\widetilde t_i^{5/6+\delta}$ and $C\widetilde t_i^{5/3+\delta}$. The initial position contributes at most $CL\rho(l_i)/\rho(t_0)$ by compactness, and Step~2 controls the inserted errors even with the flight durations.

To estimate the last passage we use $I_i(v)=f_i\lambda_i(v)$ up to the errors of Step~2, with $\psi_i,\lambda_i$ from~\eqref{eq:observed-fraction}. The proof of~\eqref{eq:partial-frozen-integral} applies from entry by the lower bound on $\mu$ in Step~2, even before the height has dropped to half its entrance value. For $D_l=\ehat_l$, the identity $(v-l_i)u_i=\log|C_i|-\log(-u_i)-z_i-\psi_i(v)$ gives
\be
 f_iD_l\psi_i
 = f_i(D_l \log|C_i|-D_l z_i)
   +\big(1+\log|C_i|-\log(-u_i)-z_i-\psi_i\big)\frac{D_lu_i}{C_i}.
\ee

Thus in $D_l(f_i\lambda_i)$ the duration occurs only through the phase. Both $\lambda_i(1-\lambda_i)$ and $\psi_i\lambda_i(1-\lambda_i)$ are bounded in a fixed strip about the real axis, as in Step~4 of~\autoref{prop:free-signed-test}. Since $\|z_i\|\lesssim \widetilde t_i^{1/6}$ at entry and $\|f_i\|\lesssim \widetilde t_i^{-1/2}$, we obtain $\|\ehat I_i(v)\|\lesssim\sqrt{\widetilde t_i}$.

For the next derivative, $v-l_i\lesssim \widetilde t_i^2$ gives $\|\ehat\psi_i\|\lesssim \widetilde t_i^2$ and $\|\ehat\ehat\psi_i\|\lesssim \widetilde t_i^3$. The homogeneous Gevrey seminorm of $\psi_i$ is small by $z(l_i)\widetilde t_i^2=o(1)$, so the strip estimate in the same proof applies to both derivatives of the scalar function defining $\lambda_i$. Thus $\|I_i(v)\|\lesssim \widetilde t_i^{-1/2}$ and $\|\ehat\ehat I_i(v)\|\lesssim \widetilde t_i^4$, including at the turn.

It follows from~\eqref{eq:upper-transfer} that $\|F(v)\|\lesssim q_i+\sqrt{\widetilde t_i}$ and $\|\ehat F(v)\|\lesssim \widetilde t_i^4$. In this differentiation $\ehat(P,P^{-1})(l_i)$ costs at most $C\widetilde t_i^\alpha$ by~\eqref{eq:position-shifts}.
{We now estimate the total variation on each normal line, using the same entrance times $l_i$ throughout the ball. Fix $x\in\Mcal_t$. On the observed part $[l_i,v]$ of each bounce, $J=2C_{A_i}W_{A_i}$ has constant sign up to the first possible contact with $|C_{A_i}|=c_0/2$. Hence $\int_{l_i}^v |J(u,x)|\,du=|I_i(v,x)|\lesssim\widetilde t_i^{-1/2}$ by the preceding estimate.

By Step~{\bf 1} of~\autoref{prop:impulse-gradient}, $L_i\mathcal D_{A_i,u}=0$. Thus $L_iF$ satisfies a linear equation with coefficient $J L_i$ up to rapidly decreasing terms. Gronwall's inequality and the entrance bound in Step~{\bf 5} give $|L_iF|\lesssim q_i$ even where $|F|$ itself may be much larger. For $4\leq n\leq9$ the projection of~\eqref{eq:spatial-impulse-operator} onto any $C_A$ or either frame matrix vanishes. Integrating their equations in absolute value, including the rapidly decreasing errors on the free portions, we obtain for each wall
\bel{eq:wall-total-variation-selected}
 \sup_{x\in\Mcal_t}\int_{t_0}^t |\del_u C_A(u,x)|\,du
 \lesssim \sum_{l_i\leq t}q_i\widetilde t_i^{-1/2}+\widetilde t_0^{-1}
 \lesssim \widetilde t_0^{-1/2+2\delta}.
\ee
The same bound holds for both frame matrices. Indeed on $H\leq\widetilde t_i<2H$ both $q_i$ and the number of terms are $\Obig(H^\delta)$ by~\eqref{eq:position-count}. The dyadic sum converges since $2\delta<1/2$. This improves the frame margins and excludes the first contact with $c_0/2$ for large $L$, without using the exit from the current bounce.\par}
\ese

The velocity equation integrated in the active direction gives $\vb(v)=\vb(l_i)+C_i I_i(v)w_{A_i}$ up to the discarded terms. {At free times the order-zero block of $\ehat\vb$ is $\Obig(\qnum)$ by~\eqref{eq:rolling-transverse-velocity}. Indeed the initial first derivatives are bounded, $1/d_j$ grows at most polynomially by Step~{\bf 2}, and the differentiated constraint and the weighted transport errors are exponentially small. For the remaining blocks the whole product bound gives $\|\ehat\vb\|\lesssim\widetilde t^{1/2+\delta}$.} {For $l_i\leq v\leq r_i$, stopping at the current time if necessary, the derivative of $C_i I_i(v)$ costs at most
$\|\ehat C_i\|\|I_i(v)\|+\|C_i\|\|\ehat I_i(v)\|\lesssim 1+\sqrt{\widetilde t_i}$.
Here all factors are restricted to $\Mcal_v$ at $z(v)$, so the first factor uses Step~{\bf 5} at entry. Hence $\|\ehat\vb(v)\|\lesssim\widetilde t^{1/2+\delta}$ for $v\leq t$ and integration gives $\|\ehat\va(t)\|\lesssim L+\widetilde t^{3/2+\delta}$.} This proves the first improvement in~\eqref{eq:velocity-shifts} for any fixed $p>4$.

The terms of order at least one now sum to $\Obig(z \widetilde t^4)$. For the square-root rates we have $\hder\asymp \widetilde t^{7/6}$ by Step~{\bf 3}. For the selected triple we also have
\be
 \widetilde t^{2/3}\lesssim\hder(t)\lesssim \widetilde t^{7/6}.
\ee
Indeed $t/\hcomp(t)\gtrsim \widetilde t^{2/3}$ and $\deltab t/\fsub(\deltab t)\gtrsim1$. In~\eqref{eq:inverse-radius-factor} the first summand has order $\widetilde t^{2-\gamma-1/(6\gamma)}$ for a power, with exponent decreasing on $[1/2,1)$, and order $\widetilde t^{5/6}$ for the logarithmic thickness. The counting term is $\Obig(\widetilde t^{5/6+\delta})$ by~\eqref{eq:position-count}. Thus the bound $\Obig(\qnum+\sqrt {\widetilde t})$ and the estimate for the homogeneous Gevrey seminorms improve the shear and torsion amplitudes for both choices. The bounds for $\va,\vb$ and the frame improve the remaining amplitudes at $z$.

The second line of~\eqref{eq:velocity-shifts} improves by the strict choice of $p'$. The constants in the free increments depend only on the initial bounds and fixed margins. Terms with bootstrap constants are absorbed by strict negative powers of $\widetilde t_0$ or exponential decay. We fix the target constants before increasing $L$. At an exit Step~5 recovers the free bound from the completed transfer. The estimate above the old cutoff in Step~2, evaluated just before the exit, supplies every newly admitted spatial derivative, including the fixed shifts. Since $z$ is continuous, this excludes a first loss both between consecutive comparison times and at a jump of $K$. {Since $\Lambda\lesssim\hder\lesssim\widetilde t^{7/6}$, we have $z\Lambda=o_L(1)$. Step~{\bf 2} gives the energy bound at every radius at most $z$. We take $R_\infty=z$ and $R_2=c_2 z$.} At a finite endpoint, the bounds through order two imply~\eqref{eq:finite-geometric-test}. Thus~\autoref{prop:two-restart} extends the solution geometrically, with the regular continuation of the observer and balls required in~\autoref{subsec:existence-statement}. If~\eqref{eq:position-growth} is saturated at the endpoint, any slightly larger exponent still satisfying~\eqref{eq:position-exponents} gives a strict local margin since $\rho>1$. The global conclusion requires the bound with a single fixed exponent throughout the development.

\vskip.2cm
\noindent{\bf 7.} \emph{Linearized energy and variation of the incoming coefficients.}
We estimate the linearized energy with the bound of Step~6 during bounces, independently of the pointwise size of $U'$. The reference energy bound~\eqref{eq:linear-ref-input} follows by monotonicity. Let $M\geq1$ bound the frame coefficients at $z$ in the fixed frame. By~\eqref{eq:frame-derivative-conversion} with $K=0$, the block of order $q$ at radius $\lambda z$ in the moving frame costs at most $(n^{3/2}M\lambda)^q$ times the fixed-frame norm through order $q$ at $z$. The square sum over $n^q$ indices accounts for $n^{q/2}$. We sum with $n^{3/2}M\lambda<1$.

Let $z_1(t)=c\widetilde t^{-D}$, $0<c\leq1$, and fix $\sigma_1>0$. By Steps~2 and~6 the full reference norms at $z$ with up to three additional derivatives are bounded by a fixed polynomial in $\widetilde t$. At $e^{\sigma_1}z_1$ each term of order at least one gains the factor $e^{\sigma_1}z_1/z$. In the coefficient formula of~\autoref{lem:energy-coefficient-structure} the exponential weights are at most one, and $\vbtot^{-1}\lesssim \widetilde t^{1/2+\delta}$. Expanding $1/\vbtot$ as in Step~4 and the exponentials about their point values, we obtain for $D$ sufficiently large
\be
  \sum_{k\geq1} B_k^\infty+\sum_{k\geq0} C_k^\infty\lesssim \widetilde t^{-2}.
\ee
Indeed the zeroth field commutator coefficient retains $e^{-\hsub}$, and the other terms cost at most a fixed polynomial times $e^{\sigma_1}z_1/z$. The polynomial powers here come from the bootstrap bounds and the tail in Step~2. Hence we can fix $D$ independently of $B$ and of $\delta\leq1/12$. The two changes of variables in~\autoref{lem:energy-stable-conversion} cost $C\widetilde t^m e^{\sigma_{\rm cv,0} a_*}$ at this radius by the same calculation with the inverse weights.

We take $e^{\sigma_1}z_1(t_0)<R_0/2$. Both terms in the initial size of~\autoref{subsec:linearized-variables-reference} then bound the initial symmetric norm by $C_L\varepsilon$. The decrease $-\dot z_1/z_1=D/\widetilde t$ absorbs the field commutators in~\eqref{eq:energy-radius-cost}. Since the spatial oscillation of $\vbtot$ is integrable by Step~2, $h(t)\leq a_*(t)+\Obig(1)$. Integrating as in~\autoref{prop:auxiliary-reference} and converting back gives
\bel{eq:ibis-position-energy}
  \|U'(t)\|_{G^2_{s,e^{\sigma_1}z_1|N}}+
  \mathcal E_{s,e^{\sigma_1}z_1|N}(t;U')^{1/2}
  \leq C_L\varepsilon \widetilde t^m e^{\sigma_{\rm cv,1} a_*(t)} .
\ee
\emph{Recovery of spatial derivatives.}
The constants are independent of the finite truncation $N$, so we may take the supremum. The polynomial factor is absorbed by increasing the coefficient of $a_*$ once, independently of $N$. This proves~\eqref{eq:ibis-polynomial-variation} for this family and hence~\eqref{eq:ibis-general-variation} by decreasing the radius. Since $a_*+\log^+(1/r)=o(K)$, the factor $e^{-\sigma_1 j}$ in~\autoref{lem:missing-orders} gives the tail~\eqref{eq:linear-admitted-tail} at $z_1$, also with the old cutoff. For every fixed integer $\nu\geq0$, we split the sum for each component $f$ of the variation at $K_f$ as in~\eqref{eq:velocity-shifts} to obtain the following estimate for some $\kappa_0>0$
\be
 \|\ehat^\nu f\|_{G^\infty_{s,z_1}}
 \leq C_{\nu,L}(1+K^s/z_1)^\nu\|f\|_{G^\infty_{s,z_1|{K_f-1}}}
       +C_{\nu,L}\varepsilon e^{-\kappa_0K}.
\ee
{For $j+\nu\leq K_f-1$} the factorial ratio is bounded by $K^{s\nu}$. {For the variation the last admitted order is $K_f-1$ with $K_f$ as in~\eqref{eq:velocity-shifts}. In particular the integral estimate applies already from total order $K-1$. For $j+\nu\geq K_f$} the fixed shifts in Sobolev embedding cost only a polynomial times $r^{-n/2}$, absorbed together with $e^{\sigma_{\rm cv,1}a_*}$ by the radius gap. The same argument applies with $K_-$ at an exit.
More precisely, for any fixed $m,\nu$ and $\sigma_1>0$, the cost of the tail, even allowing the initial conversion factor, satisfies
\be
 \widetilde t^m r^{-n/2} e^{C(L+a_*)}
 \sum_{j\geq {K-1-\nu}}(1+j)^m e^{-\sigma_1 j}
 \lesssim e^{-\sigma_1 K/2}.
\ee
Indeed $L\lesssim \widetilde t_{\rm K}^{1/2}$ and $a_*+\log^+(1/r)\lesssim \widetilde t_{\rm K}^{49/60}$ by Step~2, whereas $K\asymp \widetilde t_{\rm K}$. This comparison uses the preceding Kasner start at a left trace and requires no subsequent exit.

\emph{Errors in the varied equations during a passage.}
To estimate the discarded terms on the part of a single bounce up to the current time put $\mathcal V_i=\varepsilon+\sup_v\|U'(v)\|_{G^\infty_{s,z_1(v)}}$ on that portion. This is finite by~\autoref{lem:missing-orders} and the preceding estimate. We claim that
\bse
\be
 \mathcal V_i\leq C_L \widetilde t_i^m\big(\varepsilon+\|U'(l_i)\|_{G^\infty_{s,z_1(l_i)}}\big)
       +C_L \widetilde t_i^m e^{-\kappa_0\widetilde t_i^{1/6}} \mathcal V_i .
\ee
Indeed each varied discarded term contains a single variation with a fixed shift and retains its exponential factor. In the identities of~\autoref{prop:linear-local-trajectories} this applies to both $(\del_v\mu)'$ and $(\del_v X-\mu)'$. Thus up to errors bounded by the last term above, $\mu'(v)=\mu'(l_i)$ and $X'(v)=X'(l_i)+(v-l_i)\mu'(l_i)$. At entry we have
\be
 X'(l_i)=\frac{u_i'+u_i\big(w_{A_i}\cdot\va'(l_i)-C_i'/C_i\big)}{\mu(l_i)} .
\ee
Varying $\mu^2$ gives $\mu'(l_i)$ at polynomial cost. Differentiating $w_{A_i}\cdot\vb=\mu\tanh X$ uses only $\tanh X=(w_{A_i}\cdot\vb)/\mu$ and $1-\tanh^2 X$, avoiding division by the normal velocity at the turn. We integrate the tangential equation and $\del_v\va'=\vb'$ and use the varied primitive~\eqref{eq:upper-primitive} for $I_i'$.

For $\mathcal D_i I_i'$ the extra derivative on the entrance data is covered by the shift bound there, and on the discarded terms by the same bound at insertion. Varying~\eqref{eq:upper-transfer} now gives the claim, even before the exit. For large $\widetilde t_i$ we absorb the last term. An initial compact interval is controlled by the integral estimate and~\autoref{lem:missing-orders}. On free intervals the same absorption uses the free velocity equation followed by $\del_t\va'=\vb'$ and the discarded forces, splitting at dyadic endpoints. Thus there are $\Obig(\widetilde t^\delta)$ polynomial factors by~\eqref{eq:position-count}, giving
\bel{eq:position-coarse-variation}
 \|U'(t)\|_{G^\infty_{s,z_1(t)}}\leq C_L\varepsilon \exp(C_L \widetilde t^\delta\log t).
\ee
On a completed passage write $u_{\rm out}=w_{A_i}\cdot\vb(r_i)$. At fixed times we differentiate the identity
\be
 u_{\rm out}+u_i=\frac{u_{\rm out}^2-u_i^2}{u_{\rm out}-u_i}.
\ee
\ese
The denominator is bounded below by an inverse power by Step~2. In the numerator we use the integrated normal energy identity, so each varied term retains either an endpoint potential or a discarded force. The same holds for the term obtained by differentiating the denominator. Thus~\eqref{eq:position-coarse-variation} and~\eqref{eq:auxiliary-weight-cost} bound the varied errors at insertion by
\bse
\be
 C_L\varepsilon\exp\big(-\kappa_0 \widetilde t_i^{1/6}+C_L \widetilde t_i^{2\delta}\log \widetilde t_i+C_L \widetilde t_i^{2D/B}\big).
\ee
For each fixed $L$ this is summable with every polynomial weight by~\eqref{eq:position-exponents} and the choice of $B$. The same holds on the free dyadic pieces. The initial auxiliary norms are bounded by $C_L\varepsilon$ by~\autoref{lem:comparison-Gevrey-whole}, summing the fixed Sobolev shifts with the strict initial radius margin.

At free times the whole reflection product~\eqref{eq:rolling-whole-transport} on the initial variation of velocity and the inserted errors now gives $\|\vb'\|_{*,\widetilde t}\leq C_L\varepsilon \widetilde t^m$ for some fixed $m$. The observation and switching times are held fixed.

\emph{Estimates at successive entrances.}
For the variation take half the auxiliary radius at each entrance and denote the corresponding norm by $\|\cdot\|_i$. At this radius the reference satisfies $\|F(l_i)\|_i\lesssim \widetilde t_i^{\alpha-1/2+\delta}$ by summing~\eqref{eq:upper-transfer}, since $\|\ehat f_k\|_i\lesssim \widetilde t_k^\alpha\|f_k\|_{*,\widetilde t_k}$ for $k<i$. Put $M_i=\|C_i'\|_i+\|P'(l_i),(P^{-1})'(l_i)\|_i$. We have
\be
 f_i'=-u_i'/C_i+u_i C_i'/C_i^2,\qquad
 \|f_i'\|_i\leq C_L\varepsilon \widetilde t_i^m+C\widetilde t_i^{-1/2}M_i .
\ee
We differentiate the transfer once at each reflection and propagate by the unvaried algebraic maps. The three insertions are
\be
 e^{f_iL_i}L_i F(l_i)f_i',\qquad \mathcal D_i f_i',\qquad \mathcal D_i' f_i .
\ee
\bei
\item \emph{Variation of the algebraic transfer.} The first term costs at most $C\widetilde t_i^{\alpha-1/2+\delta}\|f_i'\|_i$. Only this term contributes to the variation of the frame.
\item \emph{Variation of the wall integral.} For $\mathcal D_i f_i'$ we use the time separation~\eqref{eq:position-delay} at half the auxiliary radii. The spatial derivative costs at most $C\widetilde t_i^{\alpha+s_*\delta}$.
\item \emph{Variation of the spatial operator.} For $\mathcal D_i' f_i$ we multiply the bound for $P'(l_i),(P^{-1})'(l_i)$ by $\|\ehat f_i\|_i\lesssim\widetilde t_i^{\alpha-1/2}$.
\eei
The last two terms affect the same components as the spatial derivative term for the reference solution. Projection onto a later active coefficient therefore gains $\widetilde t_i^{-(n-3)(1/2-\delta)}$ for both. In estimating the variation $M_j$ of the active coefficient and the two frame matrices at entry $j$, the contribution from earlier values $M_i$ is thus at most
\bel{eq:position-linear-transfer}
 C\sum_{i<j}\Big(\widetilde t_i^{\alpha-1+\delta}
     +\widetilde t_i^{\alpha+s_*\delta-1/2-(n-3)(1/2-\delta)}\Big)M_i .
\ee
\ese
The remaining terms are bounded by $C_L\varepsilon \widetilde t_j^{m'}$ for a fixed $m'\geq0$. {By~\eqref{eq:position-count} the two exponents after summation over a dyadic block are $\alpha-1+2\delta$ and $\alpha+s_*\delta-(n-2)(1/2-\delta)$. The second is the exponent in~\eqref{eq:auxiliary-projection}. It decreases with $n$ and at $n=4$ equals $\alpha-1+2\delta+s_*\delta<0$ by~\eqref{eq:position-exponents}. The first exponent is smaller by $s_*\delta$ at $n=4$ and is independent of $n$. Thus the same choice of $\delta$ gives summability for both terms throughout $4\leq n\leq9$.} Dividing by $\widetilde t_j^{m'}$ and using $\widetilde t_i\leq \widetilde t_j$, the discrete Gronwall inequality gives $M_j\leq C_L\varepsilon \widetilde t_j^{m'}$ uniformly over all entrances.

\vskip.2cm
\noindent{\bf 8.} \emph{Return to the original Gevrey order for the first variation.}
We take $z_2=z_1/\widetilde t$ to absorb the cost of the higher orders in the energy estimate while recovering the lower orders from the auxiliary norm. Up to order $k\leq \widetilde t^{2\delta}$ the ratio of the weights at $(s,z_2)$ to those at $(s_*,\widetilde t^{-\alpha}/2)$ is at most $(2c \widetilde t^{\alpha-D-1+2\delta B})^k$. For larger orders $\widetilde t^{-k}$ absorbs the exponential in~\eqref{eq:position-coarse-variation}. Thus at $z_2$ we have bounds of the form $C_L\varepsilon \widetilde t^m$ for $C_i',P'(l_i),(P^{-1})'(l_i)$ at every entrance and for $\vb'$ at every free time.

The quotient in Step~7 gives the same type of bound for $f_i'$ at $z_2(l_i)$. At half this radius its derivative costs at most an additional $C_s/z_2(l_i)$ by the factorial ratio. We now sum the three insertions of Step~7 without projection, since the algebraic products are bounded by $\exp(C\sum_i \widetilde t_i^{-1/2})$. This controls $F'$ at all free times. In the varied displacement formula each complete reflection contributes $(C_i'/C_i-u_i'/u_i)w_{A_i}$ up to the summable errors. The transport bound~\eqref{eq:rolling-whole-transport} and the polynomial flight times therefore give a polynomial bound for $\va'$ as well.

On the last passage up to the current time we apply the varied profile and primitive of Step~7 to these entrance bounds. The varied errors already have summable bounds at $z_1$. Thus $\vb',\va',I_i'$ are bounded by $C_L\varepsilon \widetilde t^m$ at $z_2/2$, increasing $m$ if necessary. At $z_2/4$ the final spatial derivative of $I_i'$ costs only $C_s/z_2$ and the transfer gives the same type of bound for $F'$. No future exit is used.

{We may therefore take $R_\infty=z_2/4$ and restrict the energy estimate~\eqref{eq:ibis-position-energy} to $R_2=c_2 R_\infty$. The polynomial prefactor is absorbed by increasing the coefficient of $a_*$ in the exponential, since $a_*\gtrsim\sqrt{\widetilde t}$. Both radii are nonincreasing, and~\eqref{R2-val} holds with $\underline R=R_2$ and $\omega=0$ after this restriction. Since $\hder(t)\gtrsim\widetilde t^{2/3}$, choosing $\lambda+2/3>\max(m,D+1)$ gives both inequalities for the loss factor in~\autoref{thm:rolling-linear-stability} with $\mathcal L_{\rm var}=C\widetilde t^\lambda$.}

Finally, if the solution reaches the next entrance, Step~2 gives the pointwise bound $C\widetilde t_{\rm K}^{5/4}$ for the inverse of the absolute normal velocity on the entire starting ball. At a sufficiently small polynomial radius the homogeneous Gevrey seminorm of the normal velocity is $o(\widetilde t_{\rm K}^{-5/4})$ by Step~6. The geometric series argument in Step~4 and the polynomial bounds on the numerators therefore give~\eqref{eq:incoming-log-speed} and~\eqref{eq:incoming-linear-speed} after a further fixed increase of the radius decay exponent, with the factor $\varepsilon$ for the variation.
\end{proof}

\section{Initial estimates for the rolling bootstrap in dimension \texorpdfstring{$n=3$}{n = 3}}
\label{sec:three-bootstrap}
\label{subsec:three-closure}

For $n=3$ we first control the incoming coefficients and their derivatives on the initial sequence of reflections. We then propagate the first variation on the interval already reached. For the nonlinear solution,~\autoref{prop:three-first-only} below gives a sufficient criterion in terms of~\eqref{eq:three-profile-budgets}. The proof of the prepared-data assertion uses the incoming speeds in~\eqref{eq:observed-speed-profile} instead. Neither estimate may use the exit of a bounce still in progress.

\subsection{Quadratic bounds for shear and torsion}
\label{subsec:three-quadratic}
\paragraph{Bootstrap bounds for the solution.}
For $n=3$ the gain of $(n-3)\delta$ in~\autoref{lem:algebraic-gain} vanishes. The wall integral at wall $1$ changes the shear $\vS_1{}^2=2C_2$, while that at wall $2$ changes the torsion $\vT^1{}_{23}=2C_1$. For the estimates at initial entrances we allow quadratic growth in the number of bounces, up to logarithmic factors. For the weaker main continuation criterion we instead use the common amplitude $\Xi_{\vS}=\deltab\hder$ for all components of shear and torsion and only the incoming test~\eqref{eq:observed-speed-profile}. In particular the stronger initial-sequence conditions below need not persist on the entire trajectory.

We take $n=3$, the data and domains specified before~\autoref{lem:position-growth}, and the margins~\eqref{eq:rolling-strengthened} for the actual thickness~\eqref{eq:single-ridge-law} with~\eqref{eq:common-switching}. We keep~\eqref{eq:position-growth} whenever it does not follow from the ridge inequality.
\bei
\item For the square-root thickness we impose~\eqref{eq:position-growth} separately.
\item For the logarithmic thickness it follows from~\autoref{lem:position-growth} for sufficiently large $L$. This also holds for the powers in~\eqref{eq:strong-ridge-position}.
\eei

We use the bootstrap derivative, frame and compression bounds of Step~{\bf 2} of~\autoref{thm:cusp-closure}. In arguments using~\eqref{eq:three-zero-target} we keep the other order-zero shear and torsion bounds; when applying~\autoref{prop:continuation-observed-speeds} we replace both of these bounds by the single amplitude above and use the reduced first derivative estimate of~\autoref{prop:velocity-input}. We omit the uniform lower bound on all wall coefficients as a separate bootstrap bound. Indeed, at entry the active height is $\hsub/3$ on the reference line labelled $x_*$ and every other height is at least $2\fsub(\vatot)-\hsub/3$. Thus either alternative of~\eqref{eq:rolling-coefficients} gives the required lower bound on the active coefficient. The spatial oscillations are exponentially small.

{In the estimates for the initial entrances below we keep the original wall alternative and compute the bootstrap compression and upper amplitudes with the square-root rates. For the continuation criterion with logarithmic thickness we use the actual $\hder$ of~\autoref{prop:continuation-observed-speeds} and, after restorations, the bounds of~\autoref{prop:energy-through-restorations} or~\autoref{cor:both-diagonal}.} Since $\fsub(y)\gtrsim\sqrt y$, the proof of~\autoref{prop:strict-compression} gives $\vatot\gtrsim\sqrt{2+t}$ and $t\vbtot\gtrsim(2+t)^{1/3}$, improving the bootstrap compression for $c_{\rm comp}$ sufficiently small. We keep the same fixed times. For the logarithmic thickness we now take $\Kmax=K_q^{(s)}$ of~\eqref{eq:smaller-frozen-order} in this section and the next. With the square-root thickness we keep~\eqref{eq:maximum-pointwise-order}. In both cases each bound on incoming data uses the cutoff already available at entry. We choose $p,D_0,D,s_*=s+B$ and $\Cen$ as in Steps~{\bf 1} and~{\bf 2} of the proof of~\autoref{thm:cusp-closure}, with $p>4$ and $2D/B<1/6$. We take $\delta>0$ so small that
\bel{eq:three-index-choices}
 2\delta<\frac{1}{4(s_*-1)},\qquad
 (3s_*+7)\delta<\frac12,\qquad
 \frac12+\delta+2\delta B<D_0 .
\ee
The last inequality of~\eqref{eq:position-exponents} concerns only the projection estimate~\eqref{eq:auxiliary-projection} for $n\geq4$. We also retain $2\delta<1/6$ and $2D/B<1/6$ for the absorption of the errors in the auxiliary norms below.
\phantomsection\label{rates:use:16787}

{We use the times of~\autoref{def:billiard-decomposition}, with $t_2=t_0\geq3$. Passage $i\geq1$ starts at $l_i=t_{2i+1}$ and ends at $r_i=t_{2i+2}$ if the exit is reached. Thus $\qnum(l_i)=i$ and $\qnum(r_i)=i+1$ at a completed exit. Within a list numbered from its first entrance, the local index may start again at $1$ while $\qnum$ keeps the global count. We keep $2+t$ in the radii and in the dyadic decomposition.}
At the $i$-th entrance $l_i$ to a bounce at wall $A_i$ we write $\widetilde t_i=2+l_i$, $\widetilde t_0=2+t_0$, ${\ell_i=\log l_i}$, $u_i=w_{A_i}\cdot\vb(l_i)$ and $C_i=C_{A_i}(l_i)$. {At an admitted entrance the positive Gevrey sum of $C_i$ at $z(l_i)$ is $\Obig(z(l_i)\widetilde t_i^p)$. With the original coefficient margins the geometric series gives $\|1/C_i\|\lesssim\ell_i$. For a restored gravitational wall the corresponding bound is $C\kappa_i\ell_i$, using~\eqref{eq:log-center-comparison} as in~\autoref{lem:restoration-turn-cost}.}
\paragraph{The energy estimates before projection.}
We first specify which parts of the proof of~\autoref{thm:cusp-closure} apply on this bootstrap interval. The comparison of $\rho^2$ with $2+t$, the passage bound~\eqref{eq:position-passage} and the count~\eqref{eq:position-count} use only the estimates through order two, the position bound and the active wall condition. In particular $C_{\rm lin}\leq2C_n$ and $h(t)+\log^+(1/r)=o(K)$ also for the old cutoff at an exit. Here $K=\Kmax(t)$ and $h(t)$ is the integral of $\sup_{\Mcal_v}\vbtot(v)$ from $t_0$ to $t$. By~\autoref{cor:uniform-entry} and Step~{\bf 3}, before projecting the spatial derivatives of the wall integrals we have
\be
 \widetilde t_i^{-5/6}\lesssim -u_i\lesssim \widetilde t_i^{-1/2},\qquad
 |\ehat u_i|\lesssim1,\qquad \qnum(t)\lesssim (2+t)^\delta .
\ee
 For the logarithmic thickness one obtains a sharper estimate. Put $A_*=\vatot(s_i,x_*)$ at the preceding Kasner start and $y=\vatot(l_i,x_*)$. Step~{\bf 1} of~\autoref{cor:uniform-entry} gives $\widetilde t_i\lesssim A_*y$ and $\fsub(y)\lesssim A_*$. Hence $y\lesssim A_*\ell_i^\beta$ and $A_*\gtrsim\sqrt{\widetilde t_i}\ell_i^{-\beta/2}$. Applying~\eqref{eq:uniform-entry} and transferring the estimate to the ball gives
\bel{eq:three-log-speed}
 -u_i\gtrsim \widetilde t_i^{-1/2}\ell_i^{-3\beta/2}.
\ee
This estimate uses no information after $l_i$.\par
\phantomsection\label{rates:use:16803}

\paragraph{The energy and the range of orders at an entrance.}
For logarithmic thickness, set $\widetilde t=2+t$ and $\ell_{\log}(t)={\log t}$. Write $[\cdot]_{k,R}$ for the order-$k$ term of~\eqref{eq:rolling-pointwise-sum}. By~\eqref{eq:passage-size-ridge}, $\widetilde t\lesssim D_q\ell_{\log}(t)^{3\beta}$, including on an unfinished bounce. On the observed part of the interval the following bounds therefore hold with the same $K$, up to and including the left trace,
\bse
\bel{eq:three-frozen-cutoff-range}
 \frac{\widetilde t^{1/s}}{\ell_{\log}(t)^{3\beta/s}}\lesssim K\lesssim\widetilde t^{1/s},
 \qquad
 L+a_*+h+\log^+(1/r)+\log t
 \lesssim\sqrt{D_q}\,({\log D_q})^{3\beta/2}=o(K).
\ee
Use the provisional estimates of~\autoref{cor:smaller-cutoff-energy}. For any fixed nonnegative integer $d$, the recovery in Step~{\bf 2} of~\autoref{thm:cusp-closure} now gives, with a constant $\delta_0>0$,
\bel{eq:three-frozen-energy-tail}
 \sum_{k+d\geq K}[\ehat^d U]_{k,z(t)}\lesssim_d e^{-\delta_0K}.
\ee
\ese
Indeed, the logarithm of the cost before summing in $k$ is bounded above by
\be
 C\bigl(L+h+\log^+(1/r)\bigr)+C_d\bigl({\log t}+\log(1+k)\bigr)-\sigma k .
\ee
The first term and the time factors are $o(K)$, uniformly in the energy truncation. For each fixed order of the sum we first take that truncation above all required Sobolev shifts, then use monotone convergence. At a strict increase of $K$, $\widetilde t\lesssim K_-^s(1+\log K_-)^{3\beta}$, so even after multiplication by a fixed polynomial the errors at successive increases are summable over the distinct old integers $K_-$. Below the cutoff one shift costs at most $K^s/z(t)\lesssim D_q/z(t)$. In particular the weights in the proof of~\autoref{lem:last-window} cost at most $\exp(C\ell_{\log}(t)^2)$, with $J(t)\lesssim\ell_{\log}(t)^{2+\beta/2}=o(K)$, and the same proof applies. This use of the energy requires no estimate at a radius larger than the one in that proof.
\phantomsection\label{rates:use:16824}

In dimension $3$, $\vT^1{}_{23}$ and $\vS_1{}^2$ may grow and occur in dominant terms of the orthonormal equations. At each point the Hamiltonian constraint and the relative error bound give
\be
 \max_A |C_A|e^{-w_A\cdot\va}
 \leq\sqrt{\Ucal_{\dom}}\lesssim\vbtot .
\ee
This controls the undifferentiated terms in~\autoref{lem:energy-scale}. For the weighted differentiated terms we use the reduced first line of~\eqref{eq:velocity-shifts} and~\eqref{eq:inactive-first-shift}. The active coefficient uses the first derivative estimate available from its entrance; in particular this estimate can be obtained from the incoming test in~\autoref{prop:continuation-observed-speeds}. Splitting off one derivative gives $\Obig(z(2+t)^p)$ for the positive orders of this coefficient and of the exponents. Expansion about the undifferentiated height thus bounds the corresponding sum for the active weighted coefficient by $Cz(2+t)^p(1+\vbtot)$. All the inactive weighted coefficients, including the non-dominant shear and torsion components, carry an inactive wall height and their fixed polynomial shifted bounds are absorbed by this weight. At a free entrance the energy estimates use the earlier passages; no active derivative bound from the new passage is needed before its incoming test. The second derivatives in the connection carry the exponentially small spatial weights of~\autoref{lem:energy-scale}. Consequently the bounds on $Z$ and $\ehat Z$ in Step~{\bf 2} hold with the same order of choice of $d,D_0$. The proof of~\autoref{prop:five-energy} now gives~\eqref{std-rolling-en} and the estimate above $K$ in~\eqref{eq:velocity-full-tail}, also for each fixed shift as in Step~{\bf 2}. {On the active passage $|C_i|^{-1}\lesssim\ell_i$ in the absence of restorations, with a polynomial cost after restoration as in~\autoref{prop:energy-through-restorations}, and $\mu^2\gtrsim \widetilde t_i^{-5/3}$,} so division in the primitive and in the displacement formula costs only a polynomial. The discarded terms, through two derivatives, remain exponentially small at insertion after~\eqref{eq:auxiliary-weight-cost}.

\paragraph{Accumulation at free times.}
We first estimate the two terms obtained by differentiating $f_i=-u_i/C_i$ in the transfer~\eqref{eq:upper-transfer}. For the derivative of the denominator we give two sufficient conditions. The first includes the last entrance even when the bounce is interrupted.

\begin{lemma}[Accumulation of the spatial derivative terms at free times]
\label{lem:three-quadratic}
At every free time $v$ of the bootstrap interval one has
\bel{eq:three-zero-accumulation}
\|\vS(v),\vT(v)\|_{L^\infty}
 \lesssim ({\qnum(v)})({\log v})
 +\sum_{r_i\leq v}({\log l_i})^2
                         \|u_i\ehat C_i\|_{L^\infty(\Mcal_{l_i})}.
\ee
In particular, if at every time $v$ reached by the solution one has
\bel{eq:three-first-entrance-test}
 \sum_{l_i\leq v}\|u_i\ehat C_i\|_{L^\infty(\Mcal_{l_i})}
 \lesssim ({\qnum(v)})^2,
\ee
then the first bound of~\eqref{eq:three-zero-target} holds at free times. The sum in~\eqref{eq:three-first-entrance-test} includes the last entrance even if the bounce is still in progress. The sum in~\eqref{eq:three-zero-accumulation} uses only complete reflections.
For the bound at free times alone it also suffices to require that at every such $v$ one has
\bel{eq:three-signed-zero-cut}
 \Bigl\|\sum_{r_i\leq v}\frac{u_i}{C_i^2}\,\mathcal D_{A_i,l_i}C_i
 \Bigr\|_{L^\infty(\Mcal_v)}
 \lesssim({\qnum(v)})^2({\log v})^2 .
\ee
\end{lemma}
\phantomsection\label{rates:use:16861}

\begin{proof}
\bse
We write $F=(\vS,\vT,P,P^{-1})$. The quotient rule and the normal velocity estimate give
\be
 |f_i|\lesssim\ell_i \widetilde t_i^{-1/2},\qquad
 |\ehat f_i|\lesssim\ell_i+\ell_i^2|u_i\ehat C_i|.
\ee
The frame coefficients in the spatial operator~\eqref{eq:spatial-impulse-operator} are bounded by the bootstrap frame margin. We apply~\eqref{eq:upper-transfer} successively at the exits, with the free evolution and the discarded terms inserted at their own times. Each step multiplies the preceding bound for $F$ by at most $1+C|f_i|$ and adds the bound for $\mathcal D_{A_i,l_i}f_i$. The products of these factors are bounded since~\eqref{eq:position-count} gives
\be
 \sum_{\widetilde t_i\geq H}|f_i|\lesssim H^{-1/2+\delta}({\log H}),\qquad H\geq 2+t_0 .
\ee
These are the algebraic maps of the shear, torsion and frame, not the reflection matrices acting on $\vb$.
The sum of discarded errors is bounded. Summing the spatial terms gives~\eqref{eq:three-zero-accumulation}. Under~\eqref{eq:three-first-entrance-test} the second sum costs at most $C({\qnum(v)})^2({\log v})^2$. In~\eqref{eq:three-zero-accumulation} we can also replace $\ehat C_i$ by $\mathcal D_{A_i,l_i} C_i$, since only the derivatives in this operator occur. We keep the full fixed-frame derivatives in~\eqref{eq:three-first-entrance-test} for estimating the displacement and the unfinished passage below. In particular, a bound $|u_i\ehat C_i|\lesssim {\qnum(l_i)}$ at each entrance suffices, but the cumulative test is weaker. With uniformly positive lower bounds for the active coefficients the logarithmic factors in~\eqref{eq:three-zero-accumulation} and the resulting quadratic free bound are unnecessary.

To prove sufficiency of the signed bound~\eqref{eq:three-signed-zero-cut}, we sum~\eqref{eq:upper-transfer} after subtracting $F(l_i)$, restricting all terms to $\Mcal_v$ before taking norms. In
\be
 \mathcal D_{A_i,l_i} f_i
 =-C_i^{-1}\mathcal D_{A_i,l_i}u_i
   +u_i C_i^{-2}\mathcal D_{A_i,l_i}C_i
\ee
the first terms cost at most $C({\qnum(v)})({\log v})$ in total by the same normal velocity bound. We keep the second terms together as in~\eqref{eq:three-signed-zero-cut}. The remaining algebraic increments are bounded by $C|f_i||F(l_i)|$. Since the target is nondecreasing and $\sum_i\|f_i\|_\infty$ is bounded, discrete Gronwall on the successive free times proves the claim.
\ese
\end{proof}

\paragraph{The product at free times.}
In the product $ST$ we write $S=\vS_1{}^2$ and $T=\vT^1{}_{23}$. The indexed $\widetilde t_i=2+l_i$ still denotes the time scale at entrance. On the bootstrap interval we can estimate the product before dividing by either factor. At every free time $v$, uniformly on $\Mcal_v$, we have
\bel{eq:three-product-free-cut}
 (ST)(v)=(ST)(t_0)
 +2\!\!\sum_{\substack{r_i\leq v\\ A_i\in\{1,2\}}}
 \bigl(\ve_3(l_i)u_i-u_i\ve_3(l_i)\log|C_i|\bigr)+\Obig(1).
\ee
Indeed at wall $1$ the spatial part of the change in $S$ is $-\ve_3(l_i)f_i$ and $T$ stays equal to $2C_i$ up to discarded errors. At wall $2$ the roles are reversed. Multiplying by $2C_i$ and differentiating $f_i=-u_i/C_i$ gives the displayed summand. At wall $3$ the change in $S$ is $-f_i\vS_1{}^3$ and $T$ is fixed to the same accuracy. By~\eqref{eq:upper-transfer} and the bootstrap bounds at entry, each algebraic contribution to the product is at most $C \widetilde t_i^{-1/2}({\qnum(l_i)})^4\ell_i^5$. On $D\leq \widetilde t_i<2D$ their sum is $\Obig(D^{-1/2+5\delta}({\log D})^5)$ by~\eqref{eq:position-count}. This is summable over dyadic $D$ by~\eqref{eq:three-index-choices}. The discarded errors, including those on free flights, remain summable after multiplication by the polynomial bounds.

At walls $1,2$ the change in $2\vbtot+\vb^1$ is $u_i$ and $\ve_3$ is fixed to leading order. Thus the correction in~\eqref{eq:corrected-product-three} cancels the derivative of $u_i$ at each such passage. For the uncorrected product these derivatives cost only $\Obig({\qnum(v)})$ in total. It therefore suffices for the two coupled components at free times that
\be
 \Bigl\|\sum_{\substack{r_i\leq v\\ A_i\in\{1,2\}}}
 u_i\ve_3(l_i)\log|C_i|\Bigr\|_{L^\infty(\Mcal_v)}
 \lesssim ({\qnum(v)})^2({\log v})
\ee
at each free time. This follows in particular from~\eqref{eq:three-first-entrance-test}. To bound $S$, apply the product estimate at the last exit from wall $1$. There $|T|^{-1}\lesssim\ell_i$ by the entrance margin and the small change in $T$. Subsequent changes in $S$ are summable by the preceding estimates. If there was no such exit, start with the initial value of $S$. Interchanging the walls gives the bound for $T$. Hence we recover the first line of~\eqref{eq:three-zero-target} for this pair without simultaneous lower bounds on both factors. The differentiated quotient in~\eqref{eq:three-quotient-two} still involves derivatives of the divisor.

\paragraph{The other components of the shear, torsion and frame.}
By the position bound~\eqref{eq:position-growth}, the algebraic contributions remain summable even with the quadratic amplitude. In particular, we do not need the linear bound at free times to improve the frame or the components outside the first line of~\eqref{std-rolling-zero}.

\begin{lemma}[Changes in the components unaffected by the spatial derivative terms]
\label{lem:three-protected-quadratic}
On an interval on which one assumes the geometric and error bounds above, assume the first bound in~\eqref{eq:three-zero-target} at its entrances, with a fixed bootstrap constant, and $0<3\delta<1/2$. Then the changes in the components in the second and third lines of~\eqref{std-rolling-zero} from their initial values are $o_L(1)$, uniformly in time on the interval on which the bootstrap bounds are assumed, including during an unfinished bounce. In particular, the wall coefficient $C_3=\vS_2{}^3/2$ stays within $o_L(1)$ of its initial value.
\end{lemma}

\begin{proof}
The operator in~\eqref{eq:spatial-impulse-operator} has zero projection on each of these components, and $L_i\mathcal D_{A_i,l_i}=0$ in the single-wall transfer. From each entrance up to any time $v$ reached during the bounce, $|I_i(v)|\lesssim\ell_i \widetilde t_i^{-1/2}$ by the normal energy and~\eqref{eq:upper-primitive}, with no use of a future exit. The algebraic change of these components therefore costs at most $C({\qnum(l_i)})^2\ell_i^3 \widetilde t_i^{-1/2}$, plus rapidly decreasing errors, using the entrance values and the bootstrap bound for the frame. Since $\qnum(l_i)\lesssim \widetilde t_i^\delta$, the sum over entrances in $H\leq \widetilde t_i<2H$ is bounded by
\be
 C H^{3\delta-1/2}({\log H})^3.
\ee
The sum from $H\geq 2+t_0\asymp L^2$ tends to zero as $L$ increases. We add the discarded errors and use the same estimate up to the observation on the final passage.
\end{proof}

\paragraph{The wall integral during an unfinished bounce.} Under~\eqref{eq:three-first-entrance-test}, we also control the first spatial derivatives of $I_i(v)$ up to the observation time $v$. The differentiated displacement formula of~\autoref{prop:joined}, paired with the current wall and using the transport estimate~\eqref{eq:wall-pair-transport}, gives $|\ehat(w_{A_i}\cdot\va)(l_i)|\lesssim \widetilde t_i$. Indeed, the flight term costs $C\widetilde t_i$ by the normal velocity estimate; the derivatives of the earlier logarithmic displacements cost at most $C\widetilde t_k^{5/6}(1+\ell_k\|u_k\ehat C_k\|_{L^\infty})$ by the lower bound on $|u_k|$ in Step~{\bf 2} of the proof of~\autoref{thm:cusp-closure}, the rolling lower bound on the active coefficient, and $|\ehat u_k|\lesssim1$. Multiplication by $C\sqrt{\widetilde t_i/\widetilde t_k}$ and~\eqref{eq:three-first-entrance-test} thus give a total bounded by $C \widetilde t_i^{5/6+2\delta}({\log l_i})$. Here we used the count~\eqref{eq:position-count}, and $2\delta<1/6$ gives $o(\widetilde t_i)$. The initial position contributes at most $C\sqrt{\widetilde t_i}$ by transport from the compact initial directions. The errors multiplied by the flight durations remain summable.

Writing the integral as $I_i(v)=f_i\lambda_i(v)$ up to the errors of~\eqref{eq:partial-frozen-integral}, we apply the phase identity of Step~{\bf 6} of the proof of~\autoref{thm:cusp-closure}. The factors $\lambda_i(1-\lambda_i)$ and $\psi_i\lambda_i(1-\lambda_i)$ are bounded on the real axis. The first derivative of $f_i$ and the product $f_i\ehat\log|C_i|$ cost at most $C({\qnum(l_i)})^2\ell_i^2$ by~\eqref{eq:three-first-entrance-test}, and $f_i\ehat(w_{A_i}\cdot\va)(l_i)$ costs $C\sqrt{\widetilde t_i}\ell_i$. The remaining term in the phase identity costs at most $C\ell_i(1+\widetilde t_i^{1/6})$ after multiplication by $\lambda_i(1-\lambda_i)$. Thus, even at the turn and with no assumption that the exit is reached, we obtain
\bel{eq:three-quadratic-partial}
 \|\mathcal D_{A_i,l_i} I_i(v)\|_{L^\infty}\lesssim \sqrt{\widetilde t_i}({\log l_i})^2.
\ee
Together with the transfer~\eqref{eq:upper-transfer} and~\autoref{lem:three-protected-quadratic}, this proves the second bound of~\eqref{eq:three-zero-target}. Both amplitudes are $o(\hder(t))$ by~\eqref{eq:position-count}. At radius $z(t)$ the terms of order at least one in the unshifted truncated norms contribute $\Obig(z(t)(2+t)^p)$ by~\eqref{eq:velocity-shifts}.

\subsection{Derivatives of the active coefficients at the first entrances}
\label{subsec:three-start}
\paragraph{Derivatives of the quotient.} To propagate the shifted bounds~\eqref{eq:velocity-shifts} we need two derivatives of $f_i$ in the full Gevrey norm at $z(l_i)$. In the fixed frame we have
\bel{eq:three-quotient-two}
\ehat_k\ehat_l f_i =-\frac{\ehat_k\ehat_l u_i}{C_i} +\frac{(\ehat_l u_i)\ehat_k C_i+(\ehat_k u_i)\ehat_l C_i +u_i\ehat_k\ehat_l C_i}{C_i^2} -2\frac{u_i(\ehat_k C_i)(\ehat_l C_i)}{C_i^3}.
\ee
The derivative $u_i\ehat_k\ehat_l C_i/C_i^2$ enters the equation for the first derivative of the other coefficient without the intervening factors of~\eqref{eq:auxiliary-projection}. The quadratic bound at order zero alone does not control this term.

\paragraph{The sign of the longitudinal contribution.}
Write $S=\vS_1{}^2$, $T=\vT^1{}_{23}$, $E_i=\ve_3(l_i)$ and $E_0=\ve_3(t_0)$. Thus $2C_1=T$ and $2C_2=S$ when the subscripts denote walls. At wall $1$ the term $-E_i f_i$ enters $S$, and at wall $2$ it enters $T$. Multiplication by the unchanged component produces the same term $2E_i u_i$ in both increments of $ST$. We first sum its longitudinal part over the entire history.

\begin{lemma}[Longitudinal part of the spatial derivatives of the incoming velocity]
\label{lem:three-longitudinal}
Let $U_i=\|u_i\|_{L^\infty(\Mcal_{l_i})}$. For a fixed field $X=\ehat_l$ or $E_0$, put
$\lambda_X=G(\va,X\vb)(t_0)/G(\va,\vb)(t_0)$.
Uniformly for every initial segment of the sequence of wall encounters up to the current time, one has
\be
 \sum_i U_i\lesssim L^{-1},\qquad
 |\lambda_X|\lesssim L,\qquad
 |Xu_i-\lambda_X u_i|\lesssim L^{-1/2}.
\ee
On the ball of the $j$-th entrance, the expression
\bel{eq:three-longitudinal}
 (ST)(t_0)+2\lambda_{E_0}\sum_{\substack{i<j\\ A_i=1,2}}u_i
\ee
has the sign of $(ST)(t_0)$ and is bounded away from zero uniformly in $j$ and $L$.
\end{lemma}

\begin{proof}
\noindent{\bf 1.} \emph{The total incoming speed.}
For $V=\sum_A w^A$ in the dual basis of~\autoref{lem:edge-basis}, $w_A\cdot V=1$. At a completed reflection $-G(V,\vb)$ changes by $u_i$ up to a rapidly decreasing error. This quantity is nonnegative by causality and initially $\Obig(L^{-1})$. We telescope at $x_*$, use $u_i<0$ and add the last entrance separately if necessary. Passing to the supremum costs $\Obig(L^{-\kappa_0})$ for each fixed $\kappa_0$ by the bound on $\ehat u_i$, the radii~\eqref{eq:prescribed-spatial-radius} and the count~\eqref{eq:position-count}.

\vskip.2cm
\noindent{\bf 2.} \emph{The transverse derivative.}
For $Z=X\vb-\lambda_X\vb$ we have $G(\va,Z)(t_0)=0$. The initial bounds give $|\lambda_X|\lesssim L$. Differentiating the Hamiltonian constraint~\eqref{Hdom} once and twice, we obtain at $t_0$
\bse
\be
 G(Z,Z)=-G(\vb,X^2\vb)+\Obig(e^{-cL})=\Obig(L^{-1}).
\ee
Indeed all wall heights are initially comparable to $L$, and $X^2\vb$ is bounded by the fixed initial radius. Compactness of the initial directions gives $|Z(t_0)|\lesssim L^{-1/2}$. At fixed times $Z$ obeys the same reflection law as $\vb$ up to the errors of Step~3 of~\autoref{thm:cusp-closure}, multiplied at most by $C L$. Thus $G(Z,Z)=\Obig(L^{-1})$ at every entrance. In the displacement formula for $G(\va,Z)$ the flight term is negligible by the differentiated constraint. The remaining increment is $-\log(|C_i|/\mu(l_i))\,w_{A_i}\cdot Z(l_i)$ up to the same errors. As in that step, the maximum $M$ of the absolute normal components on any finite prefix satisfies
\be
 M\lesssim L^{-1/2}+M\sum_i \widetilde t_i^{-1/2}\ell_i .
\ee
\ese
We absorb the sum by~\eqref{eq:position-count}. This proves the assertion for $Xu_i$.

\vskip.2cm
\noindent{\bf 3.} \emph{The initial sign.}
Write $\lambda=\lambda_{E_0}$. At $t_0$ the third momentum constraint~\eqref{Jdom} reads
\bse
\be
 ST=2G(\vb,E_0\va)-2E_0(\vb^1+\vb^2)+\Obig(L^{-1}).
\ee
The remainder consists of terms linear in $\vb$ times torsion and exponentially small terms. Its $E_0$ derivative is bounded. Differentiating the identity, using $|E_0^2\va|\lesssim L$ and $|\vb|\lesssim L^{-1}$, gives $|G(E_0\vb,E_0\va)|\lesssim1$. Consequently $|\lambda G(\vb,E_0\va)|\lesssim\sqrt L$ by Step~2. Where $|\lambda|\geq c_*L$ for a fixed $c_*>0$, we obtain
\be
 ST=-2\lambda(\vb^1+\vb^2)+\Obig_{c_*}(L^{-1/2})\qquad\text{at }t_0 .
\ee
\ese
Since $\vb^1+\vb^2\geq0$ by causality and $|ST|\geq4c_0^2$ initially, every $\lambda u_i$ has the initial sign of $ST$ there. Elsewhere the entire correction in~\eqref{eq:three-longitudinal} is bounded by $C c_*$ by Step~1. We choose $c_*$ small and then $L$ large.
\end{proof}

\paragraph{Dependence on the initial transverse derivative.}
A first derivative of the incoming speed can be of order one. To estimate its effect on successive quotients we use the size of the transverse part of the initial velocity derivative
\bel{eq:three-effective-size}
 \xi_L=\max\bigl(L^{-1},
 \max_{k,l}\|G(\ehat_k\vb,\ehat_l\vb)(t_0)\|_\infty^{1/2}\bigr).
\ee
The differentiated constraint in~\autoref{lem:three-longitudinal} gives $\xi_L\lesssim L^{-1/2}$ by polarization. In that proof the same argument gives $|Xu_i-\lambda_X u_i|\lesssim\xi_L$. Indeed $G(Z,Z)$ at the initial time is $G(X\vb,X\vb)$ up to exponentially small errors, and the term to be absorbed is unchanged. For~\eqref{eq:three-transverse-start} we have $\xi_L\asymp L^{-1}$.\par
\begin{proposition}[Derivatives of the active coefficients at the first entrances]
\label{prop:three-initial-jets}
On the bootstrap interval of~\autoref{subsec:three-quadratic}, let $m\geq1$ count the entrances reached so far, including a possible last entrance without an exit. For some fixed $c>0$, whenever $m\xi_L\leq c$ and $L$ is sufficiently large, one has
\bel{eq:three-initial-jets}
 \max_{1\leq i\leq m}\ \max_{\nu=1,2}
 \widetilde t_i^{-\nu/2}\|\ehat^\nu C_i\|_{G^\infty_{s,z(l_i)}}\lesssim m/L,
 \qquad
 \sum_{i=1}^{m}\|u_i\ehat C_i\|_{L^\infty(\Mcal_{l_i})}
 \lesssim m^2/L .
\ee
In particular~\eqref{eq:three-first-entrance-test} holds up to $2+v\leq c' L^{1/(2\delta)}$ for some fixed $c'>0$.
\end{proposition}
\begin{proof}
\noindent{\bf 1.} \emph{Weights for the successive entrances.}
With $s_*=s+B$ fixed as in~\autoref{subsec:three-quadratic}, we take $\delta$ small enough to choose $2\delta<\kappa<\min(1/4-\delta,1/(4(s_*-1)))$. For $0<\omega_i\leq1$ decreasing, put
\bse
\bel{eq:three-adaptive-scale}
 \chi_i=\min\bigl(\xi_L^{-1},\sqrt L\,(\widetilde t_i/L^2)^{\kappa/2}\bigr),\qquad
 R_i=\omega_i\chi_i/\sqrt{\widetilde t_i}.
\ee
\be
 W_{ik}=\frac{R_i^k}{k!}\prod_{p=1}^k
              \max(1,p/\widetilde t_i^\kappa)^{1-s_*}.
\ee
We write $\|\cdot\|_i$ for the sum of the fixed-frame derivative norms on $\Mcal_{l_i}$ with weights $W_{ik}$, and $\|\cdot\|_{i,+}$ for the sum over $k\geq1$. We sum over components. The norm at each order is the same as in the pointwise Gevrey sum. The product estimate follows from $\binom{k}{p}W_{ik}\leq W_{ip}W_{i,k-p}$. Also $W_{ik}/\omega_i^k$ decreases with $\widetilde t_i$, and
\be
 W_{ik}\leq (R_i \widetilde t_i^{\kappa(s_*-1)})^k/(k!)^{s_*}.
\ee
 Indeed $R_i/\omega_i$ and $R_i \widetilde t_i^{\kappa(s_*-1)}/\omega_i$ decrease, and the latter is $\Obig(L^{-1/2+2\kappa(s_*-1)})=o(1)$. The initial norms with up to three fixed derivatives of $\vb$ are therefore bounded. For the initial sum over derivatives of $F$ of order at least one we first take out a factor $R_i$ by shifting once. The cost of inserting the errors at their own times is absorbed as in~\eqref{eq:auxiliary-weight-cost}, since $2D_0/B<1/6$ and $2+r_i\lesssim \widetilde t_i^2$. For a free interval we split the errors into dyadic time intervals before changing weights.

The whole reflection product~\eqref{eq:rolling-whole-transport} acts on every spatial derivative of $\vb$ at the fixed times. Its cost from $t_0$ to the normal at entry is at most $C\sqrt{\widetilde t_i}/L$ by initial compactness and the bounded normalized wall height at $l_i$. Each error costs at most $\sqrt{\widetilde t_i}$ times a rapidly decreasing function of its insertion scale. Applying this argument also to the third derivative gives
\be
 \|\ehat\ehat u_i\|_i+\|\ehat\ehat\ehat u_i\|_i\lesssim\sqrt{\widetilde t_i}/L .
\ee
\ese
 For the term of order zero of $\ehat\ehat u_i$ we use only the projection in Step~{\bf 1} of~\autoref{lem:three-common-angular} below. Its proof uses just the preceding whole product bound and the displacement formula and is independent of the present induction. There $|h|\lesssim\xi_L^2$ by preservation of the pairing. Projecting $Z=W+(h/Y)\va^\circ$ onto the incoming normal gives
\bse
\be
 \|\ehat\ehat u_i\|_\infty\lesssim 1+i\ell_i/L+\xi_L^2\sqrt{\widetilde t_i}.
\ee
Since $W_{i,k+1}\leq R_iW_{ik}$, separating the first positive order yields
\be
 \|\ehat u_i\|_{i,+}
 \lesssim R_i\|\ehat\ehat u_i\|_\infty+R_i^2\sqrt{\widetilde t_i}/L
 \lesssim \chi_i^{-1},\qquad
 \|\ehat u_i\|_i\lesssim L U_i+\chi_i^{-1}.
\ee
\ese
Indeed $\chi_i\xi_L\leq1$, $\chi_i^3\lesssim L\sqrt{\widetilde t_i}$ and $\chi_i^2 i\ell_i/\sqrt{\widetilde t_i}\lesssim L$ since $i\ell_i\lesssim\widetilde t_i^{1/4+\delta}$ and $\chi_i^2\widetilde t_i^{-1/4+\delta}\lesssim L$ by the choice of $\kappa$. Thus we pay for the transverse derivative at its initial size once the second scale in~\eqref{eq:three-adaptive-scale} reaches $\xi_L^{-1}$.\par
\vskip.2cm
\noindent{\bf 2.} \emph{Differentiation of the denominator.}
Let $C_*$ bound $\sum_i L U_i$. For a large fixed $M$, take
\bse
\be
 \omega_*=\exp(-M(C_*+2)),\qquad
 d_i=L U_i+(\omega_*\chi_i)^{-1}+\widetilde t_i^{-\kappa/2},
 \qquad \omega_1=1,\quad \omega_{i+1}=\omega_i e^{-M d_i}.
\ee
 Since $\kappa<1/2$, we have $\chi_i^{-1}\leq \xi_L+\widetilde t_i^{-\kappa/2}$ for $L\geq1$. By~\eqref{eq:position-count}, $\sum_i \widetilde t_i^{-\kappa/2}=o_L(1)$. Thus for $m\xi_L\leq c\leq\omega_*$ and $L$ large after $\omega_*$ is fixed, $\sum_{i\leq m}d_i\leq C_*+2$ and $\omega_i\geq\omega_*$. In particular $\|u_i\|_i\lesssim d_i R_i$ by separating order zero and using the first derivative bound above. For $k\geq2$ we have
\be
 d_i R_i W_{i+1,k-1}\leq \frac{C}{M}(W_{ik}-W_{i+1,k}).
\ee
Indeed the ratio of the left side to the difference is bounded by
$d_i k\max(1,k/\widetilde t_i^\kappa)^{s_*-1}e^{-M d_i(k-1)}/(1-e^{-M d_i k})$.
For $k>\widetilde t_i^\kappa$ we have $k/\widetilde t_i^\kappa\leq d_i k$, so the exponential absorbs the extra power.

Put $\mathcal H_i=\|F(l_i)\|_{i,+}$ and $\widetilde{\mathcal H}_i=\|F(l_i)\|_{i+1,+}$, with restriction to the next ball. Separating the zeroth summand for $\ehat C_i$ from the sum over $k\geq1$ gives
\be
 \|u_i\ehat C_i\|_{i+1,+}
 \leq C d_i \mathcal H_i+\frac{C}{M}(\mathcal H_i-\widetilde{\mathcal H}_i),\qquad
 \|u_i\ehat C_i\|_\infty\lesssim \mathcal H_i/(\omega_*\chi_i).
\ee
\ese
For the first term we used $\|u_i\|_{i+1,+}\leq R_{i+1}\|\ehat u_i\|_i$ and $\|\ehat C_i\|_\infty\leq C \mathcal H_i/R_i$. For the second we used the weight difference on the orders $k\geq2$ of $C_i$. The last bound uses $U_i\lesssim \widetilde t_i^{-1/2}$ on the original entrance ball.

\vskip.2cm
\noindent{\bf 3.} \emph{Induction at order zero.}
As a bootstrap assumption we bound $\|F(l_i)\|_\infty$ by a large constant $M_0$, $|ST|(l_i)$ from below by half the uniform lower bound in~\eqref{eq:three-longitudinal}, and $\mathcal H_i$ by a small constant $\eta$. These bounds start by free evolution, with $\mathcal H_1\lesssim L^{-1/2}$. The first two bounds and~\autoref{lem:three-protected-quadratic} give uniform bounds on the inverses of all three wall coefficients. The frame transfer has no spatial term, so $\|E_i-E_0\|_\infty\lesssim_{M_0} L^{-1}$ in the fixed frame by~\autoref{lem:three-longitudinal}.

At walls $1,2$ the spatial contribution to the change of $ST$ is
$-2C_i E_i f_i=2E_i u_i-2u_i E_i\log|C_i|$.
At wall $3$ it vanishes. All algebraic increments of the product cost $\Obig_{M_0}(U_i)$ apart from rapidly decreasing errors, since the active component is unchanged at walls $1,2$. By Steps~1 and~2 the difference of $(ST)(l_j)$ from~\eqref{eq:three-longitudinal} is at most
$C_{M_0}(L^{-1}+\omega_*^{-1}\sum_{i<j}\chi_i^{-1})$.
This improves the product bound for $c$ small.

Moreover $|C_i|^{-1}\lesssim1+|F(l_i)|$ with a constant independent of $M_0$, by the lower product bound. Using this estimate on $\ehat u_i/C_i$, the prescribed frame margin in $\mathcal D_{A_i,l_i}$ and Step~2 on the differentiated denominator, we obtain the following recurrence for $N_i=1+\|F(l_i)\|_\infty$
\be
 N_{i+1}\leq (1+C L U_i)N_i+C_{M_0}\big(U_i+(\omega_*\chi_i)^{-1}\big).
\ee
Throughout the induction we include the rapidly decreasing errors in the last term. The product of the multipliers is bounded independently of $M_0$. Thus we can fix $M_0$ first and improve this bound by taking $c$ sufficiently small after $\omega_*$ is fixed.

\vskip.2cm
\noindent{\bf 4.} \emph{Spatial derivatives at the pointwise radius.}
For $\eta$ sufficiently small depending on $M_0$, the geometric series for $1/C_i$ gives $\|C_i^{-1}\|_i\lesssim1$ and $\|C_i^{-1}\|_{i,+}\lesssim \mathcal H_i$. Thus $\|f_i\|_i\lesssim U_i+R_i\|\ehat u_i\|_i\lesssim\chi_i^{-1}$. We apply Step~2 to $\ehat f_i=-(\ehat u_i)/C_i+u_i\ehat C_i/C_i^2$. In the product of the frame with $\ehat f_i$, the terms in which only the frame is differentiated cost at most $C d_i \mathcal H_i$, since $\|\ehat f_i\|_\infty\lesssim d_i$. For the other terms the full frame norm is bounded. In the differentiated quotient, the only term involving $\|\ehat C_i\|_\infty$ without a derivative on $u_i$ costs at most $C \mathcal H_i^2/(\omega_*\chi_i)\lesssim d_i \mathcal H_i$ when a derivative falls on $C_i^{-2}$. The terms with a derivative on $\ehat C_i$ use the weight difference in Step~{\bf 2}. The algebraic change in~\eqref{eq:upper-transfer} costs at most $C/\chi_i$ in the full norm. It follows that
\bse
\be
 \mathcal H_{i+1}\leq\widetilde{\mathcal H}_i+\frac{C}{M}(\mathcal H_i-\widetilde{\mathcal H}_i)
                   +C d_i \mathcal H_i+C/\chi_i.
\ee
 The constants are independent of $M$ and $\omega_*$. For $M\geq2C$, summation gives $\mathcal H_i\lesssim L^{-1/2}+\sum_{h<i}\chi_h^{-1}\lesssim i\xi_L+o_L(1)$ since $\sum_h d_h\leq C_*+2$ on the prefix. This closes the induction for small $c$. Also $\chi_h\gtrsim\sqrt L$, so $\mathcal H_i\lesssim i/\sqrt L$ and Step~{\bf 2} gives the stated cumulative bound, including the last entrance.

For $\nu=1,2$ and $k<J(l_i)\leq \widetilde t_i^{2\delta}$ as in~\autoref{lem:last-window}, $W_{i,k+\nu}=R_i^{k+\nu}/(k+\nu)!$ for large $L$. Hence
\be
 \frac{z(l_i)^k}{(k!)^s W_{i,k+\nu}}
 \lesssim R_i^{-\nu}(k+2)^\nu \big(z(l_i)/R_i\big)^k
 \lesssim (\widetilde t_i/L)^{\nu/2}.
\ee
\ese
The sum over $j\geq J(l_i)$ in~\eqref{eq:last-window} is $\Obig(\widetilde t_i^{-\kappa_0})$ for each fixed $\kappa_0$, using the fixed initial radius if the last interval reaches $t_0$. This gives the first assertion of~\eqref{eq:three-initial-jets}. Finally $m\lesssim(2+v)^\delta$ by~\eqref{eq:position-count}. Only the first $m-1$ passages required an exit.
\end{proof}

\subsection{Second spatial derivatives of the velocity}
\label{subsec:three-cancellations}
\paragraph{The angular derivative of the velocity.}
We keep the first $m$ entrances up to $v$, with no restriction on $m$. Let $\mathcal A(v)$ denote the sum in~\eqref{eq:three-first-entrance-test}. For a constant combination $X$ of the $\ehat_l$ with coefficient vector of length at most one, we isolate the part of $X(E_i u_i)$ common to all entrances. With $Y=-G(\va,\vb)$ and $\mathbf 1=(1,1,1)$, we set
\bel{eq:three-angle-flight}
 \Omega_X=\frac{\det(\mathbf 1,\vb,X\vb)}{\vbtot},\qquad
 \va^\circ(t)=\va(t)-(t-t_0)\vb(t),\qquad
 c_m(X)=\frac{\Omega_X\Omega_{E_m}}{2Y}(l_m,x_*).
\ee
The same coefficient will account for both signs in the sums over walls $1$ and $2$.

A first derivative of the velocity is tangent to the null cone at a free time, up to a rapidly decreasing error. A second derivative can have a component transverse to the cone. The following estimate separates the growth of that component from the effect of the successive displacements.

\begin{lemma}[Second derivatives of the velocity at free times and of the incoming normal speed]\label{lem:three-common-angular}
For $D=\ehat_k$ put $Z=XD\vb$ and $h=G(X\vb,D\vb)$. At every free time $v$ one has $|h|\lesssim\xi_L^2$ and
\bse
\bel{eq:three-transverse-second}
 \bigl|Z-(h/Y)\va^\circ\bigr|_{\va^{\text{unit}}}
 \lesssim 1+\frac{\qnum(v)}L\big({\log v}\big),
\ee
\bel{eq:three-full-second}
 \biggl|\,|Z|_{\va^{\text{unit}}}-\frac{\sqrt2\,(v-t_0)}{\rho(v)}\,|h|\,\biggr|
 \lesssim 1+\frac{\qnum(v)}L\big({\log v}\big).
\ee
\ese
For every $m\geq1$ and fixed $p\geq0$, one has $|c_m(X)|\lesssim L^{-1}$ and
\bel{eq:three-normal-angular}
 \sum_{i=1}^{m}\widetilde t_i^{-1/2+\delta}\ell_i^p
 \big\|X(E_i u_i)+c_m(X)(l_i-t_0)u_i\big\|_\infty
 \leq o_L(1)(1+\mathcal A(v)).
\ee
The norm is taken on each entrance ball, including the last one if the bounce is interrupted.
\end{lemma}
In Euclidean components the upper bound for $Z$ acquires at most a factor $C\va_{\rm tot}^{\text{unit}}(v)$ by the norm comparison in the proof of~\autoref{lem:euclidean-reflection-products}. At an entrance, projection onto the active normal incurs no such loss. Thus $|Z|_{\rm Eucl}\lesssim\vatot(v)/L$ by~\eqref{eq:balanced-scales} and~\eqref{eq:position-count}. The leading term in~\eqref{eq:three-full-second} costs at most $C\sqrt{2+v}/L$, and at most $C\sqrt{2+v}/L^2$ for the data in~\eqref{eq:three-transverse-start}.

\begin{proof}
\noindent{\bf 1.} \emph{Projection of the second derivative.}
At a free time, differentiating the Hamiltonian constraint~\eqref{Hdom} twice gives $G(\vb,Z)=-h$ up to a rapidly decreasing error. We keep the times fixed, so the velocity and each ordered derivative obey the same reflection law up to the defects~\eqref{eq:second-free-defects}. In particular $|G(Z,Z)|\lesssim1$ and $|h|\lesssim\xi_L^2$ by Lorentz invariance and~\eqref{eq:three-effective-size}. In the following calculation we omit rapidly decreasing errors. Their products with any fixed polynomial remain summable by~\eqref{eq:position-count}. On free flights we sum them on dyadic intervals.

In the displacement formula of~\autoref{prop:single-wall-endpoints} the flight cancels. Writing $\lambda_i=\log(|C_i|/\mu(l_i))$, we obtain at a complete reflection
\bse
\be
 (\va^\circ,Z)(r_i)
 =\big(R_{A_i}\va^\circ(l_i)+\lambda_i w_{A_i},\,R_{A_i}Z(l_i)\big),
 \qquad Y(r_i)-Y(l_i)=\lambda_i u_i .
\ee
Here $|\lambda_i|\lesssim\ell_i$, $|w_{A_i}\cdot\va^\circ(l_i)|\lesssim\sqrt{\widetilde t_i}$ and $|w_{A_i}\cdot Z(l_i)|\lesssim\sqrt{\widetilde t_i}/L$ by the whole product estimate in Step~{\bf 1} of~\autoref{prop:three-initial-jets}, independently of the number of entrances. Putting $\ell={\log v}$, we sum the changes of the pairings up to $v$ and obtain
\be
 |G(\va^\circ,\va^\circ)|\lesssim L^2+\qnum(v)\ell\,\rho(v),\qquad
 |G(\va^\circ,Z)|\lesssim L+\qnum(v)\ell\,\rho(v)/L .
\ee
\ese
Since $G(\va,Z)=G(\va^\circ,Z)-(v-t_0)h$, the identity $|Z|_{\va^{\text{unit}}}^2=G(Z,Z)+2G(\va,Z)^2/\rho^2$ gives~\eqref{eq:three-full-second}.

For $W=Z-(h/Y)\va^\circ$ we have $G(\vb,W)=0$ to the same accuracy. Thus $|G(\va,W)|/\rho=|G(\va^\circ,W)|/\rho\lesssim 1+\qnum(v)\ell/L$. To estimate $G(W,W)$ we subtract the reflected vector before taking norms. With $p_i=\va^{\text{unit}}(l_i)$ we have
\bse
\be
 W(r_i)-R_{A_i}W(l_i)
 =h(l_i)\bigg(\frac1{Y(l_i)}-\frac1{Y(r_i)}\bigg)R_{A_i}\va^\circ(l_i)
   -\frac{h(l_i)}{Y(r_i)}\lambda_i w_{A_i}.
\ee
In the norm at $R_{A_i}p_i$ this costs $C\xi_L^2\ell_i$. Indeed $|\va^\circ(l_i)|_{p_i}\lesssim\sqrt{\widetilde t_i}$ by causality and $|\vb|_{p_i}\leq\sqrt2\,Y/\rho$ at entry, while $|u_i|\lesssim\widetilde t_i^{-1/2}$ and $|w_{A_i}|_{R_{A_i}p_i}\lesssim1$. Consequently, with $M$ the supremum of $|W|_{\va^{\text{unit}}}$ at free times up to $v$, summation of the increments of $G(W,W)$ gives
\be
 M^2\lesssim (1+\qnum(v)\ell/L)^2+
         \xi_L^2\qnum(v)\ell\,M+\xi_L^4\qnum(v)\ell^2 .
\ee
\ese
Here $|W(t_0)|_{\va^{\text{unit}}(t_0)}\lesssim1$ by initial compactness. Since $\xi_L^2\lesssim L^{-1}$ and ${\qnum(v)\geq1}$, this proves~\eqref{eq:three-transverse-second}. At $l_j$ we project onto $w_{A_j}$, whose dual norm is bounded since $w_{A_j}\cdot\va(l_j)=\Obig(\widetilde t_j^{1/6})$ by~\eqref{eq:common-switching}. On $H\leq\widetilde t_j<2H$ the weighted sum of $|w_{A_j}\cdot W(l_j)|$ in~\eqref{eq:three-normal-angular} is bounded by $C({\log H})^{p+1}H^{-1/2+3\delta}$, summable with total $o_L(1)$.

\vskip.2cm
\noindent{\bf 2.} \emph{The moving frame.}
We contract with the bounded coefficients of $E_j$. When $X$ acts on these coefficients we use $|\ehat u_j|\lesssim1$ and the differentiated frame equation, which gives
\bel{eq:three-frame-derivative}
 \|\ehat P(l_j)\|_\infty
 \lesssim 1+\sum_{i<j}\big(\ell_i+\ell_i^2\|u_i\ehat C_i\|_\infty\big).
\ee
Indeed the algebraic products are bounded by~\autoref{lem:three-quadratic} and we differentiate $f_i$ at each insertion. Summation first over $j>i$ costs $\Obig(\widetilde t_i^{-1/2+2\delta}\ell_i^p)$, so the frame terms contribute $o_L(1)(1+\mathcal A(v))$.

\vskip.2cm
\noindent{\bf 3.} \emph{A single angular coefficient.}
The coefficient of $\va^\circ(l_j)$ is now $G(X\vb,E_j\vb)/Y$. Its spatial oscillation is rapidly decreasing by~\eqref{eq:prescribed-spatial-radius}. At $x_*$ its change up to $l_m$ is $\Obig(\widetilde t_j^{-1/2+\delta}\ell_j/L)$, since $h$ is preserved to rapidly decreasing accuracy and both $Y$ and the frame change by $\Obig(\ell_i U_i)$ at each reflection. Multiplication by $w_{A_j}\cdot\va^\circ=\Obig(\sqrt{\widetilde t_j})$ gives a summable error with the stated weights. The part from $w_{A_j}\cdot\va(l_j)$ costs $\Obig(\widetilde t_j^{1/6}/L)$ before weighting, leaving the term $-(l_j-t_0)u_j$. Finally for null $\vb$ and tangent derivatives we have $\vb\times X\vb=\Omega_X(\vbtot\mathbf 1-\vb)/2$. Polarization gives $2G(X\vb,D\vb)=\Omega_X\Omega_D$. At $l_m$ the constraint and its first derivative give rapidly decreasing errors in $\widetilde t_m$, which absorb every polynomial cost on the preceding interval. This identifies the coefficient in~\eqref{eq:three-angle-flight}.
\end{proof}

\subsection{Reduction of a first loss of derivative bounds to recent reflections}
\label{subsec:three-propagation}
\paragraph{Recent reflections at the opposite wall.}
We return directly to the increments of $F$ in~\eqref{eq:upper-transfer}. This argument uses~\autoref{prop:three-initial-jets}. We keep the selected times fixed in space and set
\bel{eq:three-observation-weights}
 R_j=\frac{1}{(1+j)\sqrt{\widetilde t_j}\ell_j},\qquad
 J_j=\lceil(1+j)\ell_j^2\rceil,\qquad
 \overline E_j=\sum_{p=1}^3 P^p_3(l_j,x_*)\ehat_p .
\ee
Only the coefficients of $\overline E_j$ are frozen. In the rest of this section $\|\cdot\|_j$ denotes the full norm on $\Mcal_{l_j}$ of order $s_*$ at radius $R_j$ in~\eqref{eq:three-observation-weights}. Its second subscript specifies the orders included, with $+$ denoting the sum over $k\geq1$. We leave $z$ and $\Kmax$ unchanged. Fix $0<\vartheta<1/(1+2(s_*+2)\delta)$. We write $\mathcal D_i=\mathcal D_{A_i,l_i}$.

\begin{proposition}[Derivatives of the active coefficient from recent reflections at the other wall]
\label{prop:three-short}
On the bootstrap interval of~\autoref{subsec:three-quadratic}, set $\Sigma_j=0$ at wall $3$ and, at walls $1,2$, set
\bel{eq:three-recent}
 \Sigma_j=\frac12\,\overline E_j
 \sum_{\substack{i<j,\ A_i=3-A_j\\ \widetilde t_i>\widetilde t_j^\vartheta}}\frac{u_i}{C_i}.
\ee
For sufficiently small fixed $\eta>0$, whenever $\ell_i\|C_i\|_{i,+}<\eta$ for $i<j$, one has the following estimate uniformly in $j$
\bel{eq:three-recent-reduction}
 \ell_j\|C_j-\Sigma_j\|_{j,+}
       +\ell_j\|\Sigma_j\|_{j,>J_j}=o_L(1).
\ee
Consequently a first entrance with $\ell_j\|C_j\|_{j,+}\geq\eta$ must occur at wall $1$ or $2$, with $\ell_j\|\Sigma_j\|_{j,1\leq k\leq J_j}\geq\eta-o_L(1)$. Up to but excluding such an entrance one has~\eqref{eq:three-first-entrance-test} and
\bel{eq:three-recent-shifts}
 \|\ehat^\nu C_i\|_{G^\infty_{s,z(l_i)}}\lesssim R_i^{-\nu}/\ell_i,\qquad \nu=1,2 .
\ee
The solution need only reach the entrance of this bounce.
\end{proposition}
\begin{proof}
\noindent{\bf 1.} \emph{The cost of one increment.}
We work at the earlier entrances $i<j$. By the rolling bound $|C_i|^{-1}\lesssim\ell_i$, the geometric series for $1/C_i$ gives $\|C_i^{-1}\|_i\lesssim\ell_i$ for small $\eta$. The weights $R_i^k/(k!)^{s_*}$ are dominated by the weights of Step~{\bf 1} of~\autoref{prop:three-initial-jets} with $\omega_i=1$. Thus $\|\ehat\ehat u_i\|_i\lesssim\sqrt{\widetilde t_i}/L$ on the whole history, since only Step~{\bf 2} there restricts its length. Using $|\ehat u_i|\lesssim1$ and $|u_i|\lesssim \widetilde t_i^{-1/2}$ gives
\be
 \|u_i\|_i\lesssim \widetilde t_i^{-1/2}+R_i+R_i^2\sqrt{\widetilde t_i}/L,\qquad
 \|f_i\|_i\lesssim \widetilde t_i^{-1/2}\ell_i .
\ee
The free and reflection errors remain exponentially small at insertion by~\eqref{eq:auxiliary-weight-cost}, even with radius one at order $s_*$, since $2D/B<1/6$. We subdivide the free intervals at dyadic times.

By~\eqref{eq:position-count} the last bounds for $f_i$ are summable. The frame and its inverse therefore have bounded norms by~\eqref{eq:upper-transfer}, since their evolution involves no term of the form $\mathcal D_{A_i,l_i}f_i$. Write $R_i^+=(R_i+R_{i+1})/2$, and use the same ball at both radii. Since $R_{i+1}/R_i\leq(1+i)/(2+i)$, taking one derivative costs at most
\be
 R_i^{-1}\sup_{k\geq0}(k+1)^{s_*}(R_i^+/R_i)^k
 \lesssim R_i^{-1}(1+i)^{s_*}.
\ee
Thus $\|\mathcal D_i f_i\|_{G^\infty_{s_*,R_i^+}}\lesssim(1+i)^{s_*+1}\ell_i^2$. The algebraic factor in the transfer has norm at most $1+C\|f_i\|_i$ in the induced operator norm. Iteration gives $\|F(l_i)\|_i\lesssim(1+i)^{s_*+2}\ell_i^2$ without requiring that the shear or torsion stay close to their initial values.

\vskip.2cm
\noindent{\bf 2.} \emph{Projection of the sum of increments.}
We sum~\eqref{eq:upper-transfer} in differences, inserting $(e^{f_iL_i}-\Id)F(l_i)$ and $\mathcal D_i f_i$ at their own times. For every earlier term $g$ we have
\bel{eq:three-positive-restriction}
 \ell_j\|g\|_{j,+}
 \leq\frac{\ell_j R_j}{R_i^+}\|g\|_{G^\infty_{s_*,R_i^+}}
 \leq 2\ell_i\sqrt{\widetilde t_i/\widetilde t_j}\,\|g\|_{G^\infty_{s_*,R_i^+}} .
\ee
The initial term costs $\Obig(\ell_j R_j)$ by the fixed initial radius. The algebraic increments together cost at most $C\sum_{i<j}\widetilde t_i^{-1/2}(1+i)^{s_*+2}\ell_i^4=o_L(1)$ by~\eqref{eq:position-count}. The same conclusion holds for the discarded errors.

For $E_i=\ve_3(l_i)$ we obtain the following bound in the norm of its coefficients
\be
 \|E_i-\overline E_j\|_i\lesssim \widetilde t_i^{-1/2+\delta}\ell_i^2 .
\ee
Indeed at $x_*$ we sum the frame increments from $i$ to $j-1$ by~\eqref{eq:position-count}. The oscillation at $l_i$ is exponentially small by the bootstrap bounds and the spatial radius. For the terms with at least one derivative we restrict the earlier frame increments from $R_h$ to $R_i$, at cost at most
$C R_i(1+\sum_{h<i}R_h^{-1}\widetilde t_h^{-1/2}\ell_h)$ including the initial term and errors. Consequently freezing the field in the projected spatial sum costs at most
$C\sum_{i<j}\widetilde t_i^{-1/2+\delta}(1+i)^{s_*+1}\ell_i^5=o_L(1)$.

By~\eqref{eq:spatial-impulse-operator}, projection on $C_j$ gives $-E_i f_i/2$ precisely for $A_i+A_j=3$ and zero otherwise. This gives the sign in~\eqref{eq:three-recent}. By~\eqref{eq:three-positive-restriction} the part with $\widetilde t_i\leq \widetilde t_j^\vartheta$ costs at most
\be
 C\ell_j^3 \widetilde t_j^{-1/2+\vartheta(1/2+(s_*+2)\delta)}=o_L(1),
\ee
since $i\lesssim \widetilde t_i^\delta$. For $j>1$ the remaining sum has norm at most $C(1+j)^{s_*+2}\ell_j^2$ at $R_{j-1}^+$. Above $J_j$ restriction to $R_j$ gains a factor at most $\exp(-cJ_j/(1+j))$. This absorbs every polynomial in $\widetilde t_j$ and proves~\eqref{eq:three-recent-reduction}. The sum is empty at $j=1$.

\vskip.2cm
\noindent{\bf 3.} \emph{The first two derivatives at the pointwise radius.}
The first derivative alone gives $\|u_i\ehat C_i\|_\infty\lesssim\eta(1+i)$ before the first crossing. Summing proves~\eqref{eq:three-first-entrance-test}. For $k<J(l_i)\leq \widetilde t_i^{2\delta}$ in~\autoref{lem:last-window}, we compare the shifted weights by
\be
 \frac{z(l_i)^k((k+\nu)!)^{s_*}}{(k!)^s R_i^{k+\nu}}
 \leq R_i^{-\nu}(k+2)^{\nu s_*}
       \bigl(z(l_i)\widetilde t_i^{2\delta B}/R_i\bigr)^k .
\ee
The factor after $R_i^{-\nu}$ is bounded by~\eqref{eq:three-index-choices}. We apply~\eqref{eq:last-window} to the sum over higher orders as in~\autoref{prop:three-initial-jets}. This proves~\eqref{eq:three-recent-shifts}. Finally, $J_j\lesssim \widetilde t_j^{2\delta}=o(\Kmax(l_j))$ by \eqref{eq:three-frozen-cutoff-range} for logarithmic thickness and by~\eqref{eq:position-passage} for the square-root thickness.
\end{proof}

\paragraph{The first possible loss of the derivative bound.} For $j\xi_L\leq c$ the ratio of the present weight to $W_{jk}$ for $k\geq1$ is $\Obig(1/(\omega_*(1+j)\ell_j\sqrt L))$ since $\chi_j\gtrsim\sqrt L$. Since $\mathcal H_j\lesssim j/\sqrt L$ by Step~{\bf 4} of~\autoref{prop:three-initial-jets}, we have $\ell_j\|C_j\|_{j,+}\lesssim L^{-1}$. To continue the induction it suffices to prove
\bel{eq:three-close-recent}
 \ell_j\|\Sigma_j\|_{j,1\leq k\leq J_j}\leq\eta/2
\ee
at a first entrance $j\xi_L>c$ where $\ell_j\|C_j\|_{j,+}\geq\eta$. The norm is taken after summation. By~\eqref{eq:three-recent-reduction} this would give $\ell_j\|C_j\|_{j,+}\leq\eta/2+o_L(1)<\eta$.

\subsection{Continuation estimates and the first variation in dimension \texorpdfstring{$n=3$}{n = 3}}
\label{subsec:three-continuation}
\paragraph{Derivatives of shear and torsion needed for continuation.}
At a completed reflection the derivative of $f_i=-u_i/C_i$ contains the additive term $-\ehat u_i/C_i$ and the term $(u_i/C_i)\ehat\log|C_i|$ which couples the two walls. We first give sufficient power bounds. For the initial sequence of bounces we verify the estimates for the solution and its first variation in~\autoref{prop:three-both-start} below. For longer intervals,~\autoref{prop:three-functional-growth} below leaves the growth of shear and torsion free. It separates the sum over completed reflections from the derivative of $I_i(v)$ on a passage observed before its exit. Throughout we use the pointwise Gevrey norm at $z$ and the energy estimate at all orders.

\begin{proposition}[Continuation from two spatial derivatives of the incoming coefficients]
\label{prop:three-weak-transfer}
Use the bootstrap bounds of~\autoref{subsec:three-quadratic}, allowing the free amplitude on the right of~\eqref{eq:three-relaxed-free} below and the same additional term $\sqrt{2+t}({\log t})^2$ during a bounce. Write $\|\cdot\|$ for the pointwise Gevrey norm of order $s$ at $z$ on the ball at the indicated time. Fix $5/6\leq\alpha<1-2\delta$. If at every entrance reached, including a last entrance without an exit, one has
\bel{eq:three-weak-input}
 \|\ehat\log|C_i|\|\lesssim \widetilde t_i^\alpha,\qquad
 \|\ehat\ehat\log|C_i|\|\lesssim \widetilde t_i^p,
\ee
then at every free time $v$ one has
\bel{eq:three-relaxed-free}
 \|(\vS,\vT)(v)\|+\|\ehat(P,P^{-1})(v)\|
 \lesssim ({\qnum(v)})(2+v)^{\alpha-1/2}({\log v}).
\ee
Here $p>4$ is the exponent fixed in~\eqref{eq:velocity-shifts} before choosing $D_0$. The bounds~\eqref{std-rolling-high}, \eqref{std-rolling-en} and the finite endpoint test~\eqref{eq:finite-geometric-test} follow with the cutoff fixed at the preceding exit as specified in~\autoref{subsec:three-quadratic}. If in addition~\eqref{eq:three-first-entrance-test} holds, one recovers~\eqref{eq:three-zero-target}.
\end{proposition}

\begin{proof}
\noindent{\bf 1.} \emph{The two derivatives of the quotient.}
The Hamiltonian estimate in~\autoref{subsec:three-quadratic} still applies since all bootstrap amplitudes are polynomial. The velocity estimates precede the induction on $C_i$. Indeed, the whole reflection product in Step~{\bf 1} of~\autoref{prop:three-initial-jets} acts on the initial velocity and its errors independently of the norms of the incoming coefficients. For the low orders we compare weights as in Step~{\bf 3} of~\autoref{prop:three-short}. Above $J(l_i)$ we use the proof of~\eqref{eq:last-window} as in Step~{\bf 5} of~\autoref{thm:cusp-closure}. This uses the bootstrap polynomial bounds, the inverse at the active passage and the count on the last time interval. Thus
\bse
\be
 \|u_i\|\lesssim \widetilde t_i^{-1/2},\qquad
 \|\ehat u_i\|\lesssim1,\qquad
 \|\ehat\ehat u_i\|\lesssim\sqrt{\widetilde t_i}.
\ee
Here we use the whole product for the derivatives of order at least two, the constraint projection for the first derivative and the normal velocity estimate at order zero. The positive orders of $C_i$ cost $\Obig(z(l_i)\widetilde t_i^p)$, so $\|1/C_i\|\lesssim\ell_i$ by expansion at order zero. With $\Lambda_{i,1}=\|\ehat\log|C_i|\|$ and $\Lambda_{i,2}=\|\ehat\ehat\log|C_i|\|$ for this calculation, differentiating $f_i=-u_i/C_i$ gives
\bel{eq:three-weak-cost}
\aligned
 \|\ehat f_i\| &\lesssim\ell_i(1+\widetilde t_i^{-1/2}\Lambda_{i,1})\lesssim\ell_i \widetilde t_i^{\alpha-1/2},\\
 \|\ehat\ehat f_i\| &\lesssim\ell_i\bigl(\sqrt{\widetilde t_i}+\Lambda_{i,1}+\widetilde t_i^{-1/2}(\Lambda_{i,2}+\Lambda_{i,1}^2)\bigr)
 \lesssim\ell_i \widetilde t_i^{p-1/2}.
\endaligned
\ee
\ese

\vskip.2cm
\noindent{\bf 2.} \emph{Complete transfers.}
In this proof $\widetilde v=2+v$ denotes the time scale and $\ell={\log v}$. In~\eqref{eq:upper-transfer} at a completed exit the multiplier differs from the identity by $\Obig(\widetilde t_i^{-1/2}\ell_i)$, summable by~\eqref{eq:position-count}. The frame and its inverse are bounded by the bootstrap hypotheses. Thus the term $\mathcal D_{A_i,l_i}f_i$ in the equation for $F$, and the derivative of the multiplier in the frame equation, cost at most $C\|\ehat f_i\|$ each. Summation gives~\eqref{eq:three-relaxed-free}. For the components in~\autoref{lem:three-protected-quadratic} only the algebraic change remains. With the larger free amplitude its sum over $H\leq \widetilde t_i<2H$ is bounded by $CH^{\alpha-1+2\delta}({\log H})^2$. Since $\alpha+2\delta<1$, the total change is $o_L(1)$, including on an incomplete passage. This improves the frame and inverse frame margins.

Differentiation of the transfer for $F$ now costs one second derivative of $f_i$ and a first derivative times the preceding bound for $F$ and the differentiated frame. Consequently
\be
 \|\ehat F(v)\|\lesssim \widetilde v^{p-1/2+\delta}\ell+\widetilde v^{2\alpha-1+2\delta}\ell^2 .
\ee
The rapidly decreasing errors are summed at their insertion times. Under~\eqref{eq:three-first-entrance-test} the order-zero estimate of~\autoref{lem:three-quadratic} gives the sharper quadratic bound directly.

\vskip.2cm
\noindent{\bf 3.} \emph{The last passage.}
For the entrance height $z_i=w_{A_i}\cdot\va(l_i)$ we use the position formula in Step~{\bf 6} of~\autoref{thm:cusp-closure}. Since $|u_k|^{-1}\lesssim \widetilde t_k^{5/6}$, the two derivatives of $\log(-u_k)$ cost at most $C\widetilde t_k^{5/6}$ and $C\widetilde t_k^{5/3}$. By~\eqref{eq:wall-pair-transport}, the earlier displacements therefore cost at most
\bse
\be
 \sum_{k<i}\sqrt{\widetilde t_i/\widetilde t_k}\,\widetilde t_k^\alpha\lesssim \widetilde t_i^{\alpha+\delta},\qquad
 \sum_{k<i}\sqrt{\widetilde t_i/\widetilde t_k}\,\widetilde t_k^p\lesssim \widetilde t_i^{p+\delta} .
\ee
Including the initial and flight terms gives $\|\ehat z_i\|\lesssim \widetilde t_i$ and $\|\ehat\ehat z_i\|\lesssim \widetilde t_i^{p+\delta}$. For $I_i=f_i\lambda_i$ up to the discarded error, the phase identity of the same step removes the duration from $f_i\ehat\psi_i$ after multiplication by $\lambda_i(1-\lambda_i)$. The contribution from $\ehat\log|C_i|$ costs at most $C\widetilde t_i^{\alpha-1/2}\ell_i$. For the second derivative we use $v-l_i\lesssim \widetilde t_i^2$ directly, so $\|\ehat\psi_i\|\lesssim \widetilde t_i^2$ and $\|\ehat\ehat\psi_i\|\lesssim \widetilde t_i^{p+\delta}$. The strip estimate for $\lambda_i$ applies since $z(l_i)\widetilde t_i^2=o(1)$. Thus
\be
 \|\ehat I_i(v)\|\lesssim\sqrt{\widetilde t_i}\ell_i^2,\qquad
 \|\ehat\ehat I_i(v)\|\lesssim \widetilde t_i^{p-1/2+\delta}\ell_i^3 .
\ee
\ese
Indeed $\|f_i\|\,\|\ehat\psi_i\|^2\lesssim \widetilde t_i^{7/2}\ell_i$ and $\|f_i\|\,\|\ehat\ehat\psi_i\|\lesssim \widetilde t_i^{p-1/2+\delta}\ell_i$. The transfer gives $\|\ehat F(v)\|=o(\widetilde v^p)$. Differentiating $C_i I_i=-u_i\lambda_i$ before taking norms gives $\|\ehat\vb\|\lesssim \widetilde v$ by the same phase identity, hence $\|\ehat\va\|\lesssim \widetilde v^2$ by integration.

\vskip.2cm
\noindent{\bf 4.} \emph{Improvement and change of cutoff.}
The free amplitude is $o(\sqrt{\widetilde v})$ and the additional cost of the last passage is $\Obig(\sqrt{\widetilde v}\ell^2)=o(\hder)$ since $\hder\gtrsim \widetilde v^{2/3}$ by Step~{\bf 6} of~\autoref{thm:cusp-closure}. The homogeneous sums through $K$ cost at most $Cz\widetilde v^p$ with $p>4$. The shifts in~\eqref{eq:velocity-shifts} follow by the factorial ratio within $K$ and by~\eqref{eq:velocity-full-tail} above it. At an exit we apply the latter bound with the old cutoff and use the completed transfer for the free amplitude. This gives the stated improvement by the continuity argument of that step, with constants fixed before increasing $L$. At a finite endpoint~\autoref{prop:two-restart} applies under the positive limiting radius, regular continuation of the observer and radii, and uniform spacelike margin required in~\autoref{subsec:existence-statement}.
\end{proof}

\paragraph{The two directions entering the transfer.}
Write $\mathcal D_i=\mathcal D_{A_i,l_i}$. In~\eqref{eq:spatial-impulse-operator} the only derivatives of the wall integral at wall $1$ are along $\ve_2,\ve_3$. At wall $2$ they are along $\ve_1,\ve_3$. The omitted derivative still enters the frame and the heights at later entrances. We can allow it to grow faster, without changing either Gevrey radius or the cutoff.

\begin{corollary}[First derivatives needed to bound shear and torsion at free times]\label{cor:three-projected-input}
In~\autoref{prop:three-weak-transfer} one may replace the first bound of~\eqref{eq:three-weak-input} by
\bel{eq:three-projected-input}
 \|\mathcal D_i\log|C_i|\|\lesssim\widetilde t_i^\alpha,\qquad
 \|\ehat\log|C_i|\|\lesssim\widetilde t_i^\gamma,\qquad
 1<\gamma<7/6-\delta .
\ee
One keeps~\eqref{eq:three-relaxed-free} for shear and torsion. For $\ehat(P,P^{-1})$ at free times one replaces $\alpha$ there by $\gamma$. During a bounce one allows the additional amplitude $\widetilde v^{\gamma-1/2+\delta}\ell^2$ for shear and torsion, where $\widetilde v=2+v$ and $\ell={\log v}$. The Gevrey and continuation conclusions are unchanged.
\end{corollary}
\phantomsection\label{rates:use:17362}

\begin{proof}
\noindent{\bf 1.} \emph{Completed passages.} The quotient rule and the bounded frame give
\bse
\be
 \|\mathcal D_i f_i\|\lesssim\ell_i\widetilde t_i^{\alpha-1/2},\qquad
 \|\ehat f_i\|\lesssim\ell_i\widetilde t_i^{\gamma-1/2},\qquad
 \|\ehat\ehat f_i\|\lesssim\ell_i\widetilde t_i^{p-1/2},
\ee
since $2\gamma<p$. Only the first estimate enters the additive term of~\eqref{eq:upper-transfer} at a free time. The frame and its inverse evolve by the algebraic multiplier alone up to the discarded errors. Differentiating this multiplier uses the second estimate. Thus Step~{\bf 2} above gives the stated free bounds, and differentiation of the full transfer gives
\be
 \|\ehat F(v)\|\lesssim
 \widetilde v^{p-1/2+\delta}\ell+
 \widetilde v^{2\gamma-1+2\delta}\ell^2=o(\widetilde v^p).
\ee
\ese
The summable changes of the protected components still use $\alpha$ since they involve only the values at entry.

\vskip.2cm
\noindent{\bf 2.} \emph{Up to the observation time.} In Step~{\bf 3} above the displacement sum for $\ehat z_i$ now costs $C\widetilde t_i^{\gamma+\delta}$, which also bounds the flight term. In particular $\|\ehat\psi_i\|\lesssim\widetilde t_i^2$ still holds. The phase identity and the second derivative estimate of that step yield
\be
 \|\ehat I_i(v)\|\lesssim\ell_i^2\widetilde t_i^{\gamma-1/2+\delta},\qquad
 \|\ehat\ehat I_i(v)\|\lesssim\ell_i^3\widetilde t_i^{p-1/2+\delta}.
\ee
The first bound is $o(\hder(v))$. In the differentiated transfer the products of first derivatives cost at most $C\ell^3\widetilde v^{2\gamma-1+2\delta}=o(\widetilde v^p)$. Differentiating $C_i I_i=-u_i\lambda_i$ up to the discarded error gives $\|\ehat\vb\|\lesssim\widetilde v^{\gamma+\delta}$ by the same phase identity, hence $\|\ehat\va\|\lesssim\widetilde v^{1+\gamma+\delta}$. Both exponents are below $p$. This proves the improvement in Step~{\bf 4} above, with the original free amplitude for shear and torsion at an exit.
\end{proof}

\paragraph{Weaker requirements up to an interruption.}
At a last bounce observed only up to $v_i<r_i$ (or with no exit yet defined), put $\theta_i=\lambda_i(v_i,x_*)$ as in~\eqref{eq:observed-fraction}. With $\Lambda_{i,1},\Lambda_{i,2}$ as in Step~{\bf 1} of the proof of~\autoref{prop:three-weak-transfer}, we may replace~\eqref{eq:three-weak-input} at this entrance alone by
\bel{eq:three-stop-cost}
 \theta_i \Lambda_{i,1}\lesssim \widetilde t_i,\qquad
 \theta_i(\Lambda_{i,2}+\Lambda_{i,1}^2)\lesssim \widetilde t_i^p .
\ee
Indeed all the displacement terms in Step~{\bf 3} use strictly earlier entrances. For any one of the fixed fields $X$, differentiation of the leading primitive gives
\bel{eq:three-stop-identity}
 X(f_i\lambda_i)
 =\lambda_i(2\lambda_i-1)Xf_i
  -2f_i\lambda_i(1-\lambda_i)\bigl(Xz_i+(v-l_i)Xu_i\bigr).
\ee
The first coefficient vanishes at the turn of the frozen profile. Throughout the observed portion, $\|\lambda_i\|\lesssim\theta_i$, and the same bound holds for its first two derivatives with respect to the phase. In fact the phase increases at $x_*$ and the scalar function $1/(1+e^{-2\psi})$ on a small fixed complex disk about any real $\psi$ is bounded by a constant times its value at the center. The spatial oscillation and the positive Gevrey sum of the phase are small by the bootstrap bounds and the choice of $D_0$. For the duration term in~\eqref{eq:three-stop-identity} we use the phase identity of Step~{\bf 3}. At second order the products involving $\Lambda_{i,1}$ or $\Lambda_{i,2}$ cost at most
\be
 C\ell_i \widetilde t_i^{-1/2}\theta_i
 \bigl(\Lambda_{i,2}+\Lambda_{i,1}^2+\widetilde t_i^2 \Lambda_{i,1}\bigr)\lesssim \ell_i \widetilde t_i^{p-1/2}.
\ee
This proves the same estimates up to $v_i$. When the height has stayed above $\hsub(l_i)/6$, the integrated forces are rapidly decreasing with the required shifts and neither test at this last entrance is needed. The free estimate at an exit uses the complete transfer.

\paragraph{Energy of the first variation.}
The part of Step~{\bf 7} of~\autoref{thm:cusp-closure} up to~\eqref{eq:position-coarse-variation} is independent of the estimate for the projection onto an active coefficient. We verify its hypotheses for $n=3$. For the variation estimates we again put $\widetilde t=2+t$ and $z_1=c\widetilde t^{-D}$ as in that proof. At $z$ the reference bounds with up to three additional derivatives are polynomial in $\widetilde t$, including at the turn. {Let $M(t)$ bound the frame and its inverse at $z$. Under~\eqref{eq:both-diagonal-frame} one may use $M(t)=C(1+\log t)^{2+\beta}$. In~\eqref{eq:frame-derivative-conversion} the term of order $j\geq1$ at $e^{\sigma_1}z_1$ in the moving frame costs at most $(3^{3/2}M(t)e^{\sigma_1}z_1/z)^j$ times the fixed-frame norm at $z$. Take $D$ sufficiently large once. The geometric sum is then bounded by $CM(t)e^{\sigma_1}z_1/z$, still absorbing all fixed polynomial costs below. The matrices in the algebraic changes of variables occur only to fixed powers.} The inverse powers of $\vbtot$ cost at most $C\widetilde t^{1/2+\delta}$ per factor. In~\autoref{lem:energy-coefficient-structure} the undifferentiated dominant terms are controlled by the Hamiltonian constraint as above, and the field commutator at order zero carries $e^{-\hsub}$. Thus for $D$ sufficiently large, independently of $B$ and of the truncation $N$, we obtain
\bse
\be
 \sum_{k\geq1} B_k^\infty+\sum_{k\geq0} C_k^\infty\lesssim \widetilde t^{-2}.
\ee
The decrease $D/\widetilde t$ of the logarithm of the radius absorbs the field commutator in~\eqref{eq:energy-radius-cost}. With the initial margin $e^{\sigma_1}z_1(t_0)<R_0/2$, integration and~\autoref{lem:energy-stable-conversion} give, for fixed $m,C_0>0$
\bel{eq:three-var-energy-all}
 \|U'(t)\|_{G^2_{s,e^{\sigma_1}z_1|N}}
 +\mathcal E_{s,e^{\sigma_1}z_1|N}(t;U')^{1/2}
 \leq C_L\varepsilon \widetilde t^m e^{C_0 a_*(t)} .
\ee
\ese
We can take the supremum over $N$. The gap $\sigma_1$ pays for all fixed shifts above the cutoff by~\autoref{lem:missing-orders}, since $a_*+\log^+(1/r)=o(K)$ also at a left limit. For logarithmic thickness the same summation as in~\eqref{eq:three-frozen-energy-tail}, now with $\sigma_1$ and $C_0a_*$ in place of $\sigma$ and $C_{\rm tr}h$, gives
\bel{eq:three-frozen-variation-tail}
 \sum_{k+d\geq K}[\ehat^d U']_{k,z_1(t)}
 \lesssim_{d,L}\varepsilon e^{-\delta_1 K}
\ee
for each fixed $d$ and some $\delta_1>0$. The energy itself still carries the exponential in~\eqref{eq:three-var-energy-all}. The estimates below the cutoff are handled on the reached intervals, while the reference bounds hold.

\paragraph{Variation on an incomplete passage.}
At $z_1$ a fixed shift within the cutoff costs a power of $K^s/z_1$. Consequently each discarded term on the portion of a bounce reached so far costs at most $C_L\widetilde t_i^m e^{-c_1 \widetilde t_i^{1/6}}$ times $\varepsilon+\sup_v\|U'(v)\|_{G^\infty_{s,z_1(v)}}$ on that portion, for some $c_1>0$ and after increasing $m$. In~\autoref{prop:linear-local-trajectories} the divisions at entry cost at most $C\widetilde t_i^{5/6}$ for $1/\mu$ and $C\ell_i$ for $1/C_i$ in the original wall alternative. {After a restoration the latter cost is polynomial by Step~{\bf 1} of~\autoref{cor:both-diagonal}. The polynomial bound applies also in the norm at $z_1$ by~\eqref{eq:log-center-comparison} and restriction. It changes only the polynomial prefactor in the discarded terms.} At the turn we differentiate $\mu\tanh X$ directly. The duration is at most $C\widetilde t_i^2$, so the varied primitive and the transfer cost only a further polynomial, also for the spatial derivative of the primitive. We absorb the discarded terms for large $\widetilde t_i$ and use the energy bound on the initial compact interval. On free intervals we integrate the varied velocity first, splitting at dyadic endpoints. The product of these polynomial bounds over at most $C(\widetilde t^\delta+\log t)$ pieces gives~\eqref{eq:position-coarse-variation}. At completed exits the normal energy identity of Step~{\bf 7} preserves the small factor also after variation. Thus the varied errors at order $s_*$ and radius one cost at most
\be
 C_L\varepsilon\exp\big(-c_1 \widetilde t_i^{1/6}+C_L\widetilde t_i^{2\delta}\log l_i+C_L\widetilde t_i^{2D/B}\big)
\ee
by~\eqref{eq:auxiliary-weight-cost}, decreasing $c_1$ if necessary. This bound is summable with every polynomial weight by~\eqref{eq:three-index-choices} and $2D/B<1/6$.
\paragraph{Variation of the velocity at free times.}
The preceding argument gives bounds uniform in $L$ when we measure the initial variation in the pointwise norm. In particular we can estimate the variation of the velocity without first estimating the variation of the incoming coefficients.

\begin{proposition}[First variations on a bootstrap interval in dimension $3$]\label{prop:three-uniform-variation}
On the reference interval of~\autoref{subsec:three-quadratic}, suppose the polynomial reference, shifted derivative and frame bounds established above hold, with uniform constants. {These may be the bounds of~\autoref{prop:energy-through-restorations}, including~\eqref{eq:restoration-shear-only}, or the bounds of~\autoref{cor:both-diagonal}. In either case keep the absolute diagonals fixed when taking a variation. No estimate of the variation of an active coefficient is assumed.} Let $U'$ solve the linearized vacuum equations and constraints with $\|U'(t_0)\|_{G^\infty_{s,R_0/2}}\leq1$, including the inverse frame. For $L$ sufficiently large and every fixed integer $k\geq0$, one has
\bse
\bel{eq:three-uniform-variation}
 \|\ehat^k U'(t)\|_{L^\infty(\Mcal_t)}
 \leq C_k\exp\big(C_k(2+t)^\delta\log t\big).
\ee
For the logarithmic thickness in~\eqref{eq:single-ridge-law}, one has the sharper estimate
\bel{eq:three-logarithmic-variation}
 \|\ehat^k U'(t)\|_{L^\infty(\Mcal_t)}
 \leq C_k\exp\big(C_k(\log t)^{2+\beta/2}\big).
\ee
At each free time $v$ and each entrance $l_i$, respectively, one has
\bel{eq:three-uniform-free}
 \|\ehat^k\vb'(v)\|_{L^\infty(\Mcal_v)}
 \leq C_k (2+v)^{1/2+\delta}/L,\qquad
 \|\ehat^k u_i'\|_{L^\infty(\Mcal_{l_i})}\leq C_k\sqrt{\widetilde t_i}/L .
\ee
\ese
The constants are independent of $L$, of the number of completed passages and of the endpoint. All variations are taken at fixed times. The estimate~\eqref{eq:three-logarithmic-variation} includes the last interrupted bounce, but does not give polynomial growth of the variation of the wall coefficients.
\end{proposition}
\phantomsection\label{rates:use:17459}

\begin{proof}
\noindent{\bf 1.} \emph{Uniformity of the bounds.}
Take $e^{\sigma_1}z_1(t_0)<R_0/4$. The initial fixed shifts cost a uniform constant, and the conversion to the symmetric variables costs at most $C\widetilde t_0^m e^{CL}$ by the initial bounds on $\va$ and the expansion about its point values. In the energy estimate above we may therefore replace $C_L\varepsilon$ by $Ce^{CL}$ after increasing $m$. If we set $\widetilde t_{\rm K}=2+t_{2q}$ for the preceding Kasner epoch, then $L\lesssim\sqrt{\widetilde t_{\rm K}}$, $a_*+\log^+(1/r)=o(K)$ also at the old cutoff. For~\eqref{eq:maximum-pointwise-order} this follows from~\eqref{eq:position-passage} and its proof. For~\eqref{eq:smaller-frozen-order} with logarithmic thickness we use the sharper comparison in~\autoref{cor:smaller-cutoff-energy}. Thus the high orders with any fixed shift cost at most $C_k e^{-\sigma_1 K/2}$ at $z_1$.

In particular the large factor from the initial conversion need never enter the estimate for a passage. Indeed for any fixed shift $d$ the sum of the high orders in~\eqref{eq:three-frozen-variation-tail} for the normalized data is bounded by
\be
 C_d\exp\bigl(C_d(L+a_*+\log^+(1/r)+\log(2+t))\bigr)
 \sum_{j\geq K-d}(1+j)^{C_d}e^{-\sigma_1 j}
 \lesssim_d e^{-\sigma_1 K/2}.
\ee
Use $(1+j)^{C_d}\lesssim_d e^{\sigma_1j/4}$ and~\eqref{eq:three-frozen-cutoff-range} for the logarithmic family. The same estimate at $K_-$ bounds the entire increment, regardless of the number of new orders. For the lower orders a shift costs at most $(K^s/z_1)^d$ as long as all shifted orders stay below $K$. Splitting at $j+d=K$ thus bounds the shifted sum by a polynomial times one plus the unshifted sum. In a discarded product one first extracts the small wall factor from the reference coefficients. The remaining factors consist of polynomially bounded reference norms and a single shifted variation. This is why the initial conversion factor does not multiply the error on each successive piece.

{On each observed piece retain the sum at $z_1$ through the cutoff. Add one to the sum to include the tail in~\eqref{eq:three-frozen-variation-tail}. For a passage starting at $l_i$, put $x_i=2+l_i$. By the incomplete-passage estimate above the supremum of this augmented sum is bounded by $C x_i^m$ times its incoming value plus $C x_i^m e^{-c_1x_i^{1/6}}$ times the same supremum. The latter coefficient is below $1/2$ uniformly since $x_i\gtrsim L^2$. No division by the velocity at the turn or use of a future exit occurs. At an increase of the cutoff the new terms are included in the old tail, so the augmented sum increases by at most a fixed factor. Apply the same estimate on the free pieces divided at dyadic endpoints.

There are at most $C(\qnum(t)+\log t)$ pieces and changes of cutoff. From the initial unit bound, taking logarithms and restoring the tail with shift zero gives
\bel{eq:three-variation-reached-sum}
 \log\bigl(1+\|U'(t)\|_{G^\infty_{s,z_1(t)}}\bigr)
 \le C(1+\qnum(t)+\log t)\log t .
\ee
Here the constant is independent of the order to be extracted. The coarse count gives~\eqref{eq:three-uniform-variation} and~\autoref{cor:logarithmic-bounce-count} gives~\eqref{eq:three-logarithmic-variation}, since for fixed $k$ extraction costs only $(k!)^s z_1(t)^{-k}$. For a growing list one must retain this factor, as in Step~{\bf 2} of~\autoref{cor:three-actual-string} below.}

For the inverse frame the same conclusion also follows directly by differentiating $P^{-1}P=\mathrm{Id}$ at fixed reference. The product $-P^{-1}P'P^{-1}$ costs at most two additional factors bounded by~\eqref{eq:both-diagonal-frame} in the arbitrary diagonal case. Their logarithms are absorbed in~\eqref{eq:three-variation-reached-sum}. This conversion is made once at the observation time.

\vskip.2cm
\noindent{\bf 2.} \emph{The whole reflection product.}
Across a completed passage the differentiated error in the reflection law, with $k$ fixed spatial derivatives, costs at most $C_k\exp(-c_1\widetilde t_i^{1/6}+C_k \widetilde t_i^{2\delta}\log l_i)$ after reducing $c_1$. This follows by varying the normal energy identity before dividing by the difference of the two normal speeds, as in Step~{\bf 7} of~\autoref{thm:cusp-closure}. Free dyadic pieces satisfy the same estimate at their starting times. The wall labels and selected times in this identity are fixed. Hence no derivative acts on a reflection matrix. In~\eqref{eq:rolling-whole-transport} the distance sum is bounded by $C\sum_i \ell_i/\sqrt{\widetilde t_i}$ since the height at the minimum is $\Obig(\ell_i)$. The initial term divided by $\rho(t_0)$ costs $C_k/L$ by compactness of the initial directions. At insertion, the conversion to the norm associated with $\va^{\text{unit}}$ costs only a polynomial. Summing the errors from $\widetilde t_0\asymp L^2$ by~\eqref{eq:position-count} thus costs $o(L^{-1})$. At $v$ the conversion back costs $C(2+v)^\delta$ by~\eqref{eq:position-growth}, while at $l_i$ the normal has bounded dual norm since its normalized height is $\Obig(\widetilde t_i^{-1/3})$. Multiplication by the final hyperbolic radius gives~\eqref{eq:three-uniform-free}.
\end{proof}
\paragraph{The coefficient needed for the linearized estimate.}
On an interval covered by~\autoref{prop:three-weak-transfer}, we only need a polynomial estimate for the variation of the active coefficient itself. More precisely, with $z_1$ as in~\eqref{eq:three-var-energy-all}, it suffices to prove, for some fixed $\gamma_1$ and $D'\geq D+1$,
\bel{eq:three-weak-var}
 \sum_{0\leq k\leq \widetilde t_i^{2\delta}}[C_i']_{k,\widetilde t_i^{-D'}}
 \leq C_L\varepsilon \widetilde t_i^{\gamma_1} .
\ee
Indeed at $z_2=c\widetilde t^{-D'}$, with $c\leq1$, the remaining orders gain $\widetilde t^{-k}$ over $z_1$ and absorb~\eqref{eq:position-coarse-variation}. The same comparison gives polynomial bounds for the velocity variation and one derivative at free times by the whole product acting at order $s_*$ and radius one on the initial variation and the summable errors. We choose $D'>2\delta B$.

Thus~\eqref{eq:three-quotient-variation} below costs at most $C_L\varepsilon \widetilde t_i^{\gamma_3}$ for a fixed $\gamma_3$. We first vary the frame and its inverse in~\eqref{eq:upper-transfer}. Their equations involve no spatial derivatives of the wall integral, and the sum of $\|f_i\|$ is bounded, so the varied frames grow at most polynomially. At $z_2/2$ one derivative of $f_i'$ costs only $C_s/z_2(l_i)$ by the factorial ratio. Summing the variations of $\mathcal D_{A_i,l_i} f_i$, including the variations of the frame coefficients, now gives the same type of bound for $F'$ at free times. Step~{\bf 8} of~\autoref{thm:cusp-closure} applies to the displacements and the last passage at $z_2/2$ and $z_2/4$, with the radius exponent increased accordingly. This gives the pointwise estimate of~\autoref{thm:rolling-linear-stability}.\par

\paragraph{First variations at fixed times.}
We use the radii~\eqref{eq:three-observation-weights} and write $\|\cdot\|_{i,1/2}$ for the norm at order $s_*$ and radius $R_i/2$. By~\eqref{eq:rolling-whole-transport} the whole reflection product acting on the initial velocity variation and the inserted errors bounds $u_i'$ and one fixed derivative by $C_L\varepsilon \widetilde t_i^m$ at any sufficiently small fixed radius of order $s_*$. This also bounds $\|u_i'\|_{i,1/2}$. In
\bel{eq:three-quotient-variation}
 f_i'=-\frac{u_i'}{C_i}+\frac{u_i C_i'}{C_i^2}
\ee
only the second term contains $C_i'$. For $\gamma_1$ sufficiently large put $M=\max_{i<j}\widetilde t_i^{-\gamma_1}\|C_i'\|_{i,1/2}$, with $M=0$ for $j=1$. With~\eqref{eq:three-observation-weights} we obtain
\bel{eq:three-short-var}
 \widetilde t_j^{-\gamma_1}\Bigl\|C_j'+\frac12\overline E_j
      \sum_{\substack{i<j,\ A_i+A_j=3\\ \widetilde t_i>\widetilde t_j^\vartheta}}
                  \frac{u_i C_i'}{C_i^2}\Bigr\|_{j,1/2}
 \leq C_{L,\gamma_1}\varepsilon+o_L(1)M .
\ee

Indeed, treating $C_i'$ as given in~\eqref{eq:three-quotient-variation}, we sum first in the frame equation and then in the other equations, with one derivative as in Step~{\bf 1} of~\autoref{prop:three-short}. The initial variation, errors and $u_i'$ cost a fixed polynomial independently of $\gamma_1$. The term containing $C_i'$ costs $CM \widetilde t_i^{\gamma_1-1/2}\ell_i^2$ in $f_i'$ and, after summation, $CM \widetilde t_i^{\gamma_1-1/2+\delta}\ell_i^2$ in the frame. At $R_i^+/2$ the spatial insertion $\mathcal D_i f_i'$ costs $CM \widetilde t_i^{\gamma_1+(s_*+1)\delta}\ell_i^3$. For $e^{f_i L_i}L_i F(l_i)f_i'$ and $\mathcal D_i'f_i$ we use the bounds for $F$ and $\|\ehat f_i\|_{i,1/2}\lesssim (1+i)\ell_i^2$ from the full radius $R_i$. The bounded algebraic products then give $\|F'(l_i)\|_{i,1/2}\lesssim M \widetilde t_i^{\gamma_1+(s_*+2)\delta}\ell_i^4$ for this part.

In Step~{\bf 2} of~\autoref{prop:three-short} the increment $(e^{f_i L_i}-\Id)F'(l_i)$ and the error of freezing $E_i$ each cost $CM \widetilde t_i^{\gamma_1-1/2+(s_*+2)\delta}\ell_i^5$. After summation and division by $\widetilde t_j^{\gamma_1}$ this is $o_L(1)M$ since $(s_*+3)\delta<1/2$. The terms with $\widetilde t_i\leq \widetilde t_j^\vartheta$ have the same bound since $\vartheta(\gamma_1+(s_*+2)\delta)<\gamma_1$. This proves~\eqref{eq:three-short-var}. Above $J_j$, restriction from $R_{j-1}^+/2$ gives $C_{L,\gamma_1}\varepsilon+o_L(1)M$ after division by $\widetilde t_j^{\gamma_1}$ for $j>1$. A uniform bound $C_{L,\gamma_1}\varepsilon$ on the differentiated sum with weight $\widetilde t_j^{-\gamma_1}$ would therefore give $\|C_j'\|_{j,1/2}\lesssim_{L,\gamma_1}\varepsilon \widetilde t_j^{\gamma_1}$ by absorption.
\paragraph{The solution and its variation at the first entrances.}
The weights used to start the nonlinear induction also control its linearization. We use the decrease of the weights twice, first on the reference coefficient and then on its variation.

\begin{proposition}[The solution and its first variation on the initial sequence of bounces]\label{prop:three-both-start}
Let $n=3$. Take the initial family, rates, domains, rolling margins and normalized position bound in~\autoref{subsec:three-quadratic}, with the exponents in~\eqref{eq:three-index-choices}. For a sufficiently small fixed $c>0$ and all sufficiently large $L$, up to any time $v$ with at most $c/\xi_L$ entrances, where $\xi_L$ is given by~\eqref{eq:three-effective-size}, one has~\eqref{std-rolling-high}, \eqref{std-rolling-en} and~\eqref{eq:three-zero-target}. For a compatible first variation of initial size $\varepsilon$ one has both Gevrey estimates of~\autoref{thm:rolling-linear-stability}, with constants allowed to depend on $L$. At sufficiently small polynomial radii one also has~\eqref{eq:incoming-log-speed} and~\eqref{eq:incoming-linear-speed}. These bounds include a last incomplete bounce and apply in particular for $2+v\leq c' L^{1/(2\delta)}$ with $c'>0$ sufficiently small. For the logarithmic thickness in~\eqref{eq:single-ridge-law} one may instead take
\bel{eq:three-log-time}
 \log v\leq c'\xi_L^{-2/(2+\beta)} .
\ee
In particular~\eqref{eq:three-transverse-start} allows $c''L$ entrances and $\log v\leq c''L^{2/(2+\beta)}$ in the logarithmic case.
\end{proposition}

\begin{proof}
\noindent{\bf 1.} \emph{The decrease of the weights.}
For~\eqref{eq:three-log-time},~\autoref{cor:logarithmic-bounce-count} gives at most $1+C(c')^{1+\beta/2}/\xi_L$ entrances, counting the last one whether or not its exit has occurred. We decrease $c'$ to stay within the stated range. By~\autoref{prop:three-initial-jets} and the comparison immediately before~\eqref{eq:three-close-recent}, no first loss is possible in this range. Indeed $\chi_i\gtrsim\sqrt L$ and $\mathcal H_i\lesssim i/\sqrt L$ still give $\ell_i\|C_i\|_{i,+}\lesssim L^{-1}$ for every $i\leq c/\xi_L$. The improvement above proves the nonlinear assertions, starting from the strict initial margins. We return in this proof to $W_{ik},R_i,d_i,M$ and the norms of~\autoref{prop:three-initial-jets}. Put
\bse
\be
 \mathcal N_i=\|F'(l_i)\|_i,\qquad
 \widetilde{\mathcal N}_i=\|F'(l_i)\|_{i+1},\qquad
 \Delta_i=\mathcal H_i-\widetilde{\mathcal H}_i\geq0 .
\ee
 The recurrence for $\mathcal H_i$ in Step~{\bf 4} of that proof gives $\sum_{i<m}\Delta_i\lesssim1$ for $m\xi_L\leq c$. Indeed, rearranging and summing bounds $(1-C/M)\sum_{i<m}\Delta_i$ by $\mathcal H_1+C\sum_{i<m}d_i \mathcal H_i+C\sum_{i<m}\chi_i^{-1}$. The constants here are independent of $M$ once the bound for $F$ has been fixed. We have $\|u_i/C_i^2\|_i\lesssim d_iR_i$. As in Step~{\bf 2} of the same proof we obtain
\be
 \|\ehat(u_i/C_i^2),\ehat f_i\|_{i+1}\lesssim d_i+\Delta_i/M,\qquad
 \|(u_i/C_i^2)\ehat C_i'\|_{i+1}
 \leq C d_i \mathcal N_i+\frac{C}{M}(\mathcal N_i-\widetilde{\mathcal N}_i).
\ee
\ese
Indeed the derivative of order one costs $R_i^{-1}$ times the original norm. From order two onwards the factor $d_iR_i$ pays for the shift by the difference of the weights. For the first estimate we also use $\|\ehat u_i\|_i\lesssim d_i$ and the bound on the geometric series for $1/C_i$. For the second, $C_i'$ is a fixed component of $F'(l_i)$ up to a constant factor.

\vskip.2cm
\noindent{\bf 2.} \emph{The differentiated transfer.}
The bound for the velocity variation at a fixed radius obtained above applies in the norms with weights $W_{ik}$ by Step~{\bf 1} of~\autoref{prop:three-initial-jets}. Thus $u_i'/C_i$ and its first derivative at the next radius cost at most $C_L\varepsilon \widetilde t_i^{\gamma_3}$ for a fixed $\gamma_3$. Indeed the derivative of $1/C_i$ costs at most $C/(d_iR_i)$, which grows at most polynomially. With $B_i=e^{f_iL_i}$ we have
\bse
\be
 F'(l_{i+1})=B_iF'(l_i)+B_iL_iF(l_i)f_i'
             +\mathcal D_i'f_i+\mathcal D_i f_i'+\mathcal R_i' .
\ee
The coefficients of $\mathcal D_i'$ cost at most $C \mathcal N_i$ since the field varies through the frame at entry. We insert~\eqref{eq:three-quotient-variation} before estimating. In $\ehat\big((u_i/C_i^2)C_i'\big)$ only $(u_i/C_i^2)\ehat C_i'$ costs a difference of variation norms. The other term costs $C(d_i+\Delta_i/M)\mathcal N_i$. Using $\|B_i-\Id\|_i\lesssim d_iR_i$ and the summable varied errors gives
\be
 \mathcal N_{i+1}\leq\widetilde{\mathcal N}_i+\frac{C}{M}(\mathcal N_i-\widetilde{\mathcal N}_i)
        +C(d_i+\Delta_i/M)\mathcal N_i+C_L\varepsilon \widetilde t_i^{\gamma_3} .
\ee
\ese
We take $M$ sufficiently large in both inductions before fixing $c$. Since $\widetilde{\mathcal N}_i\leq \mathcal N_i$, summation with $\sum_{i<m}(d_i+\Delta_i)\lesssim1$ and~\eqref{eq:position-count} gives $\mathcal N_j\lesssim_L\varepsilon \widetilde t_j^{\gamma_3+\delta}$. The initial term follows from the strict initial radius margin and the summable free errors, with the varied velocity integrated once for the position. No exit after $l_j$ is needed.

\vskip.2cm
\noindent{\bf 3.} \emph{Return to the original Gevrey order.}
At $z_2=z_1/\widetilde t$ and $k\leq \widetilde t_i^{2\delta}$, we have $W_{ik}=R_i^k/k!$ and $z_2(l_i)\leq R_i$. For higher orders $\widetilde t_i^{-k}$ absorbs the exponential in~\eqref{eq:position-coarse-variation}. We thus have polynomial bounds times $\varepsilon$ for $F'(l_i)$ at $(s,z_2)$ and for $\vb'$ at free times by the same comparison with the fixed auxiliary radius. We sum the varied displacement formula as in Step~{\bf 8} of~\autoref{thm:cusp-closure}, using $|u_i|^{-1}\lesssim \widetilde t_i^{5/6}$ and the whole reflection product. This bounds $\va'$ at free times. The varied primitive up to $v$ and its spatial derivative at $z_2/2$ and $z_2/4$, respectively, give the polynomial bounds during the last passage. Choosing $\lambda$ as in that step proves the pointwise assertion, including the inverse frame. The energy assertion was proved above.

For a Kasner start $t_{2q}$ followed by an entrance, write $\widetilde t_{\rm K}=2+t_{2q}$. As in Step~{\bf 2} of~\autoref{thm:cusp-closure}, \autoref{cor:uniform-entry} and the spatial oscillation bound give $|w_A\cdot\vb(t_{2q})|^{-1}\lesssim \widetilde t_{\rm K}^{5/4}$ throughout the starting ball. At a smaller polynomial radius, the positive orders of this velocity component cost $o(\widetilde t_{\rm K}^{-5/4})$ by~\eqref{eq:velocity-shifts}. The geometric series for the inverse thus has norm $\Obig(\widetilde t_{\rm K}^{5/4})$. Both numerators are polynomially bounded, with the factor $\varepsilon$ for the variation. Increasing the radius decay exponent once gives both relative estimates through $\Kmax(t_{2q})-1$. Finally~\eqref{eq:position-count} gives the stated time range after reducing $c'$.
\end{proof}

\subsection{Spatial derivatives and the number of earlier entrances}
In~\eqref{eq:impulse-gradient-sum} we add the changes at completed bounces before estimating their spatial derivative. When we differentiate the changes of $ST$, the leading second derivatives of the velocity have the same sign at walls $1$ and $2$. This gives a lower bound for $|ST|$ that improves the estimate each time we divide by this product. We can therefore compare the number of entrances as $2+t$ doubles with the normal speeds at earlier entrances.

For $D\geq1$ a power of $2$, let $\mathcal J_D$ consist of the indices with $D\leq\widetilde t_i<2D$ and $l_i\leq v$. Put
\be
 n_D=\#\mathcal J_D,\qquad
 \widetilde u_i=\begin{cases}
 \sqrt{\widetilde t_i}\,|u_i(x_*)|,& A_i=1,2,\\
 0,& A_i=3,
 \end{cases}
 \qquad
 \mathcal V(D)=\sum_{B<D}\Bigl(\sum_{i\in\mathcal J_B}\widetilde u_i\Bigr)^2 .
\ee
The outer sum is over powers of $2$. It uses only velocities at entrances before $D$, including the entrance to a bounce still in progress at $2+t=D$.

\begin{proposition}[Spatial derivatives at entry in dimension $3$]\label{prop:three-block-entrances}
In dimension $3$, the conclusions of~\autoref{prop:three-both-start} hold for the same data and parameters with the bound on the total number of entrances replaced by
\bel{eq:three-local-count}
 \max_D \frac{\xi_L n_D}{\sqrt{1+\xi_L^2 \mathcal V(D)}}\leq c
\ee
up to the observation time $v$, for $c>0$ sufficiently small and $L$ sufficiently large. At every entrance up to $v$, including that of an unfinished bounce, one has
\bel{eq:three-block-jets}
 \|\ehat^\nu\log|C_i|\|_{G^\infty_{s,z(l_i)}}\lesssim
 (\widetilde t_i/L)^{\nu/2}\quad(\nu=1,2),\qquad
 |(ST)(l_i)|\gtrsim 1.
\ee
In particular, one may replace $\mathcal V(D)$ in~\eqref{eq:three-local-count} by $\log D$, decreasing $c$ if necessary. For the logarithmic thickness in~\eqref{eq:single-ridge-law} with $0<\beta<1$, these conclusions hold up to any observation time for which the rolling margins~\eqref{eq:rolling-strengthened} persist on the balls $\Mcal_t$ and the observer and balls satisfy the assumptions of~\autoref{subsec:existence-statement} on regular continuation, positive limiting radius and uniform spacelikeness of the lateral boundary. For every fixed $\beta>0$ they hold at least up to
\bel{eq:three-longer-log}
 \log v\leq c'\xi_L^{-2/\beta}
\ee
for a sufficiently small fixed $c'>0$.
\end{proposition}
For $\beta<1$ the count suffices at all times. For larger $\beta$ the count alone need not give the small constant in~\eqref{eq:three-local-count}. In dimension $3$, the summation in~\eqref{eq:log-cone-sum} uses $\beta>2$.
\phantomsection\label{rates:use:17589}

\begin{proof}
\noindent{\bf 1.} \emph{The signed sum at entry.}
Write $F_i=(\vS,\vT,P,P^{-1})(l_i)$ and $\mathcal D_i=M_i\ehat$ as in~\eqref{eq:spatial-impulse-operator}. At $l_j$ only completed passages contribute. With $f_i=-u_i/C_i$ and $B_i=\exp(f_iL_i)$, summation of~\eqref{eq:upper-transfer} gives
\be
 \sum_{i<j}\mathcal D_i f_i
 = F_j-F_1-\sum_{i<j}(B_i-\Id)F_i+\text{error}.
\ee
The outer derivative in~\eqref{eq:impulse-gradient-sum} acts also on $M_i$. We include the free evolution and the errors of the completed reflections in the error term, rapidly decreasing at each insertion scale as in Step~{\bf 1} of~\autoref{prop:three-initial-jets}.

Start the following induction at the first entrance $i_0$ with $\widetilde t_{i_0}\geq L^8$. Through this entrance~\autoref{prop:three-both-start} applies since $i_0\lesssim 1+L^{8\delta}$ and $\xi_L\lesssim L^{-1/2}$. This also disposes of the case with no such entrance. Twice applying the passage bound~\eqref{eq:position-passage} gives $\widetilde t_{i_0}\lesssim L^{16}$. Write $C_{A,i}=C_A(l_i)$ and $H_i=C_{1,i}C_{2,i}=(ST)(l_i)/4$.

Fix an arbitrary last entrance $m\geq i_0$. For $i\leq m$ let $D_i$ be the power of $2$ with $i\in\mathcal J_{D_i}$, and write $y_i=\vatot(l_i,x_*)/\rho(l_i,x_*)$. Freeze $E_m$ at $x_*$ in the fixed frame and call the resulting field $X$. Set
\be
 \zeta=\frac{\Omega_X^2}{2Y}(l_m,x_*),\qquad
 \Gamma(D)=\sqrt{1+\zeta \mathcal V(D)},\qquad \Gamma_i=\Gamma(D_i).
\ee
By~\eqref{eq:three-angle-flight} and the reflection law, $0\leq\zeta\lesssim\xi_L^2$. Thus $\sqrt\zeta\,n_D/\Gamma(D)\lesssim c$ by monotonicity in $\sqrt\zeta$. Since $\widetilde u_i\lesssim1$, we have $\Gamma(2D)^2\leq (1+C c^2)\Gamma(D)^2$ and $\Gamma_i\lesssim 1+\sqrt\zeta\,i$. We shall prove $|H_i|\gtrsim\Gamma_i$ for $i_0\leq i\leq m$.

We first estimate the two derivatives of the incoming velocity. By the dual basis identity of~\autoref{lem:edge-basis} and the projection in~\eqref{eq:three-transverse-second}, one has
\bse
\be
 \sum_{\substack{i_0\leq h<i\\ A_h=A}} Xu_h
 =G(w^A,X\vb(l_{i_0})-X\vb(l_i))+\text{error},\qquad
 |X\vb(l_i)|_{\va^{\text{unit}}}\lesssim\sqrt\zeta+\widetilde t_i^{-1/4},
\ee
\be
 X^2u_i=-\zeta(l_i-t_0)u_i+\Obig(\widetilde t_i^{1/6}).
\ee
\ese
Indeed $G(X\vb,X\vb)$ at $l_i$ differs from $\zeta Y(l_m,x_*)$ by a rapidly decreasing error at $i$, by transport from $i$ to $m$ and the spatial oscillation bound. In Step~{\bf 2} of~\autoref{lem:three-longitudinal}, before subtracting the longitudinal part, $|G(\va,X\vb)|\lesssim L+i\ell_i$. This gives the first norm estimate since $\rho^2\asymp\widetilde t_i$. The incoming normal has bounded dual norm, so $|Xu_i|$ has the same bound. We shall estimate the Euclidean components more precisely in Step~{\bf 7}. For the second derivative, the normal component of $\va(l_i)$ costs $\Obig(\widetilde t_i^{1/6})$ and the projected remainder costs $C(1+i\ell_i/L)$. The change of $Y$ from $i$ to $m$ costs $C\widetilde t_i^{-1/2+\delta}\ell_i$ as in Step~{\bf 3} of~\autoref{lem:three-common-angular}. The same projection with the mixed angular product in~\eqref{eq:three-angle-flight} gives
\be
 \|X\ehat u_i,\ehat X u_i\|_\infty
 \lesssim \sqrt{\zeta}\,\xi_L\sqrt{\widetilde t_i}+\widetilde t_i^{1/6}.
\ee

\vskip.2cm
\noindent{\bf 2.} \emph{The cost of a spatial derivative at each entrance.}
At walls $1,2$ the change of the opposite coefficient involves $u_i E_i\log|C_{A_i,i}|$. We first consider the derivative in the fixed direction $X$ and estimate $E_i-X$ in Step~{\bf 3}. Only the term with no derivative on $u_i$ raises the order on the logarithm. Its weight therefore involves the actual normal speed at entry. When one derivative falls on $u_i$, the order on the logarithm is unchanged, but there are as many choices for this derivative as there are differentiations. We account for these two contributions separately.\par
Keep the initial sign of $H_i$ and assume in the bootstrap that $|H_i|\geq c_*\Gamma_i$ for a small fixed $c_*>0$ up to the entrance preceding a possible first failure. At $i_0$ this holds with a strict margin since $\Gamma_{i_0}=1+o_L(1)$. We improve it in Step~{\bf 7} at $x_*$, which suffices by spatial oscillation.

Use the weights $W_{ik}$ of Step~{\bf 1} of~\autoref{prop:three-initial-jets}, with its exponent $\kappa$. In particular $\kappa<1/32$ and $\delta<1/100$ by the choice of $B$. From $i_0$ onwards use all ordered derivatives in the fields $X$ and $(\sqrt L/\chi_i)\ehat_l$. We choose
\bse
\bel{eq:three-speed-loss}
\begin{aligned}
 \chi_i&=\min\bigl(\zeta^{-1/2},\sqrt L(\widetilde t_i/\widetilde t_{i_0})^{\kappa/2}\bigr),
 & R_i&=\omega_i\chi_i/\sqrt{\widetilde t_i},\\
 d_{i,0}&=\frac{\widetilde u_i}{\chi_i\Gamma_i},
 & d_{i,1}&=\frac{\mathbf 1_{\{A_i\ne3\}}|Xu_i(x_*)|}{\Gamma_i}+\widetilde t_i^{-\kappa/2}.
\end{aligned}
\ee
We omit the first term of the minimum if $\zeta=0$. Thus $\chi_i\gtrsim\sqrt L$ and $\chi_i^{-1}\lesssim\sqrt\zeta+\widetilde t_i^{-\kappa/2}$ since $\widetilde t_{i_0}\lesssim L^{16}$. At wall $3$ the spatial term in the change of $ST$ vanishes. We estimate its contribution to the other torsion components separately in Step~{\bf 3}. Choose $\omega_{i_0}>0$ small enough to dominate the new weights by the earlier ones at $i_0$, where $\chi_{i_0}\asymp\sqrt L$. For a large fixed $M$ and $\theta=1/10$ set
\be
 d_i=d_{i,0}/\omega_i+d_{i,1},\qquad
 \omega_{i+1}=\min\bigl(1,\omega_i e^{-M d_i}(\widetilde t_{i+1}/\widetilde t_i)^\theta\bigr).
\ee
Only $d_{i,0}$ is divided by $\omega_i$. Indeed the shift costs $|u_i(x_*)|/(\Gamma_i R_i)$ at walls $1,2$. Before the time factor and the minimum, the decrease of $\omega_i$ is at most $M(d_{i,0}+\omega_i d_{i,1})$.

To check the lower bound $\omega_i\geq\omega_*=\omega_{i_0}/3$, work up to its first possible failure. For transfers preceding that index, Step~{\bf 1} and the count condition~\eqref{eq:three-local-count} give
\be
 \sum_{\substack{i\in\mathcal J_D\\ i\geq i_0}}d_i
 \lesssim_{\omega_*}\frac{\sqrt\zeta}{\Gamma(D)}
 \sum_{\substack{i\in\mathcal J_D\\ A_i=1,2}}(\widetilde u_i+1)
             + D^{\delta-\kappa/2}
 \lesssim_{\omega_*} c+o_L(1).
\ee
For $h<j$ the interval from $l_h$ to $l_j$ meets at most $2+\log_2(\widetilde t_j/\widetilde t_h)$ such intervals. Take $h=i_0$ or the last preceding index where $\omega_h=1$. For $c$ small and then $L$ large, $M\sum_{h\leq i<j}d_i\leq\log 2+\theta\log(\widetilde t_j/\widetilde t_h)$. Hence $\omega_j\geq\omega_h/2$, ruling out the first failure. We estimate the sums of $d_{i,0}$ and $d_{i,1}$ independently of the count condition in~\autoref{lem:three-speed-sums} below.\par

For the transfer from $i$ to $i+1$ temporarily multiply $R_{i+1}$ by $(\widetilde t_{i+1}/\widetilde t_i)^\theta$ and denote the resulting weights by $\overline W_{i+1,k}$. Since $2\theta+\kappa/2+\kappa(s_*-1)<1/2$,
\be
 \overline W_{i+1,k}\leq e^{-M d_i k}W_{ik},\qquad
 d_i R_i\overline W_{i+1,k-1}\leq (C/M)(W_{ik}-\overline W_{i+1,k})\quad(k\geq2).
\ee
\ese
The first inequality holds also for $k=1$. Indeed the recovery of $\omega_i$ and the temporary enlargement together cost at most $(\widetilde t_{i+1}/\widetilde t_i)^{2\theta k}$. The multipliers of the transverse fields are nonincreasing. The product estimate is unchanged since the fields are fixed in space and time within each norm. The second follows from the ratio in Step~{\bf 2} of the same proof since $d_i\geq\widetilde t_i^{-\kappa/2}$. We use the enlarged radius only on the transfer of the entrance data. For an error inserted at $w$ we use the actual next radius. Relative to the weights with $\omega=1$ at $w$, each positive order gains at least $((2+w)/\widetilde t_{i+1})^\theta$. The factor $((2+w)/\widetilde t_i)^\theta$ is absorbed by rapid decay at $w$. For errors estimated at entry and inserted at exit we use $2+r_i\lesssim\widetilde t_i^2$.

\vskip.2cm
\noindent{\bf 3.} \emph{Relative derivatives of the wall coefficients.}
Set $G_{A,i}=\log|C_{A,i}|$ for $A=1,2,3$, using~\autoref{lem:three-protected-quadratic} for wall $3$. In this proof the subscript $i$ on a norm indicates the weights of Step~{\bf 2}. With $\nu_*=1/16$, put
\bse
\be
 \mathcal H_i=\sum_A\|G_{A,i}\|_{i,+}+\|(P,P^{-1})(l_i)\|_{i,+}
              +\widetilde t_i^{-\nu_*}\|F_i\|_{i,+}.
\ee
We work up to a first loss of a fixed small bound on $\mathcal H_i$. This sum is $o_L(1)$ at $i_0$ by Steps~{\bf 3} and~{\bf 4} of~\autoref{prop:three-initial-jets}. We now derive the velocity bounds that justify the weights. At walls $1,2$, for any of the differentiation fields $V$ of Step~{\bf 2}, we have
\bel{eq:three-speed-split}
 \frac{\|u_i\|_i}{R_i\Gamma_i}+\frac{\|V u_i\|_i}{\Gamma_i}\lesssim d_i,
 \qquad
 \frac{\|V u_i\|_{i,+}}{\Gamma_i}
 \lesssim \omega_i d_{i,0}+\widetilde t_i^{-\kappa/2}.
\ee
Indeed, in an orthonormal Lorentz frame at $\va^{\text{unit}}(l_i,x_*)$ the time component of $V\vb$ is $O(\widetilde t_i^{-1/4})$ by the displacement estimate in Step~{\bf 1}. The component along the spatial direction of $\vb$ has the same bound, by the differentiated constraint and $-G(\va^{\text{unit}},\vb)=Y/\rho$. In dimension $3$ there is just one remaining direction. Along it the component of $V\vb$ has modulus at most $C/\chi_i$ by preservation of the pairings and $L\xi_L^2\lesssim1$. For $X\vb$ its modulus is $\sqrt{Y(l_m,x_*)\zeta}+O(\widetilde t_i^{-1/4})$. Since $\chi_i^{-1}\lesssim\sqrt\zeta+\widetilde t_i^{-\kappa/2}$, projecting both vectors onto the same bounded wall normal gives $|Vu_i(x_*)|\lesssim |Xu_i(x_*)|+\widetilde t_i^{-\kappa/2}$, also when $\zeta=0$. Spatial oscillations on the entrance ball are rapidly decreasing.

This projection also explains why the two losses must be distinguished. Write $Y_i=Y(l_i,x_*)$ and $\rho_i=\rho(l_i,x_*)$. At $x_*$ we have
\bel{eq:three-speed-angle}
 \bigl(|Xu_i|^2+\zeta Y_m(\rho_i u_i/Y_i)^2\bigr)^{1/2}
 =\sqrt{2\zeta Y_m}+O(\widetilde t_i^{-1/4}).
\ee
Indeed $w_{A_i}$ has squared Lorentz norm $2$ and time component $O(\hsub(l_i)/\rho_i)=O(\widetilde t_i^{-1/3})$. Its component along the spatial direction of $\vb$ is $\rho_i u_i/Y_i+O(\widetilde t_i^{-1/3})$ by the constraint. The remaining component gives $Xu_i$ upon multiplication by the corresponding component of $X\vb$, up to $O(\widetilde t_i^{-1/4})$. Thus $d_{i,0}+d_{i,1}\asymp\sqrt\zeta/\Gamma_i+\widetilde t_i^{-\kappa/2}$ at walls $1,2$. A small normal speed improves the term divided by $\omega_i$ even when the sum of the two losses is comparable to the cost of counting each entrance.

For two such fields $V,W$, the projection~\eqref{eq:three-transverse-second} gives $|VWu_i|\lesssim\chi_i^{-2}\widetilde t_i|u_i(x_*)|+\widetilde t_i^{1/6}$ since $|G(V\vb,W\vb)|\lesssim\chi_i^{-2}$. The first positive order costs $R_i$ times this bound. The remaining orders cost at most $C R_i^2\sqrt{\widetilde t_i}/L$ by the whole reflection product argument for the third derivative in Step~{\bf 1} of~\autoref{prop:three-initial-jets}. Indeed the new $\chi_i$ is still bounded by $\sqrt L(\widetilde t_i/L^2)^{\kappa/2}$, so the same factorial comparison applies to the initial data and each inserted error by~\eqref{eq:auxiliary-weight-cost}. Since $\chi_i^2\leq L(\widetilde t_i/\widetilde t_{i_0})^\kappa$, the last two remainders after weighting are $O(\widetilde t_i^{-\kappa/2})$. This proves the second estimate. Separating order zero and using $\|u_i\|_{i,+}\lesssim R_i\max_V\|Vu_i\|_i$ gives the first. At all three walls we also have
\be
 \|F_i\|_i\lesssim\widetilde t_i^{\nu_*},\qquad
 \|V u_i\|_i\lesssim1/\chi_i,\qquad
 \|u_i\|_i\lesssim1/\sqrt{\widetilde t_i},\qquad
 \|1/C_i\|_i\lesssim\ell_i .
\ee
\ese
For the velocity these coarser estimates follow from the same projections with $\widetilde u_i$ replaced by the uniform upper bound for $\sqrt{\widetilde t_i}U_i$ at every wall. The last bound uses the active wall margin and expansion of the exponential of $-G_{A_i,i}$ about its point value. For either wall $A=1,2$ we also have $\|1/C_{A,i}\|_i\lesssim \widetilde t_i^{\nu_*}$ by the product bound, and $\|1/H_i\|_i\lesssim1/\Gamma_i$.

At wall $A=A_i\in\{1,2\}$ write $B=3-A$. Apart from the free errors, the relative change of $C_{B,i}$ is
\bse
\be
 \frac{C_{B,i+1}-C_{B,i}}{C_{B,i}}
 =\frac{E_i u_i-u_i E_iG_{A,i}}{2H_i}+\mathcal R_{B,i}.
\ee
Here and below we estimate transferred terms at the enlarged next radius. The algebraic changes of $F_i$ have norm at most $C\ell_i\widetilde t_i^{\nu_*-1/2}$ by the preceding estimates. Thus $\mathcal R_{B,i}$ and the relative changes with no spatial term cost $\Obig(\widetilde t_i^{-1/4})$, including at wall $3$.

The components of $E_i-X$ in the fixed frame cost $\Obig(\widetilde t_i^{-1/12})$ in the full norm. At $x_*$ we sum $C\ell_h U_h$ from $i$ to $m-1$. For the positive orders we sum the initial frame and its earlier algebraic increments. Each increment costs at most $C\ell_h\widetilde t_h^{-1/4}$ in its own norm by the estimates above and, before $i_0$, by Step~{\bf 4} of~\autoref{prop:three-initial-jets}. Restriction gains $(\widetilde t_h/\widetilde t_i)^\theta$, also before $i_0$ since $\omega$ was then decreasing. This proves the claimed decay by~\eqref{eq:position-count}. In particular the cost $\chi_i/\sqrt L$ of recovering an unscaled field is absorbed in $E_i-X$.

At walls $1,2$ we take $g=G_{A_i,i}$. For any of the new fields $V$ the shift estimate of Step~{\bf 2} gives
\be
 \Gamma_i^{-1}\|u_i V g\|_{\overline{i+1}}
 \leq C d_i\|g\|_{i,+}+(C/M)(\|g\|_{i,+}-\|g\|_{\overline{i+1},+}).
\ee
For the undifferentiated $Vg$ we use $R_i\|Vg\|_\infty\lesssim\|g\|_{i,+}$ and~\eqref{eq:three-speed-split}. From order two of $g$ onwards we use the difference of the weights. In the positive orders of $(Xu_i)/H_i$, the terms with a derivative on the inverse product cost $C d_i\mathcal H_i$. Only $\|Xu_i\|_{i,+}/\Gamma_i$ remains as a source.

We now estimate the spatial term in $F_i$ at all three walls. In particular at wall $3$ the operator in~\eqref{eq:spatial-impulse-operator} still acts on the torsion components with upper index $2$. Since $\|V G_{A_i,i}\|_{\overline{i+1}}\lesssim (R_i d_i)^{-1}\mathcal H_i$ by~\eqref{eq:three-speed-loss} and the weight difference, the product rule for $f_i=-u_i/C_i$ gives
\bel{eq:three-speed-full}
 \widetilde t_i^{-\nu_*}\|\mathcal D_i f_i\|_{\overline{i+1}}
 \lesssim \widetilde t_i^{-\nu_*}\ell_i\frac{\chi_i}{\sqrt L}
 \Bigl(\frac1{\chi_i}+\frac{\mathcal H_i}{\sqrt{\widetilde t_i}R_i d_i}\Bigr)
 \lesssim_{\omega_*} \widetilde t_i^{-\kappa/2}.
\ee
Here $\chi_i/\sqrt L$ restores the unscaled fields and we used $d_i\geq\widetilde t_i^{-\kappa/2}$ and $\nu_*>\kappa$. For $M,L$ large the relative increments have norm less than $1/2$. For the errors on a free interval we use the actual next weights, dividing by the coefficient at entry after restriction. The polynomial cost of this division is absorbed by the rapid decay. Taking the logarithm of one plus each increment and multiplying the resulting positive sums by $(\widetilde t_i/\widetilde t_{i+1})^\theta$ gives
\be
 \mathcal H_{i+1}\leq(\widetilde t_i/\widetilde t_{i+1})^\theta
 \Bigl(\overline{\mathcal H}_i+\frac CM(\mathcal H_i-\overline{\mathcal H}_i)
      +C d_i\mathcal H_i+C\omega_i d_{i,0}+C\widetilde t_i^{-\kappa/2}\Bigr).
\ee
\ese
In $\overline{\mathcal H}_i$ we use the enlarged weights on the next ball and keep the factor $\widetilde t_i^{-\nu_*}$. Thus for $M$ sufficiently large the first two terms together are at most $\mathcal H_i$. The sum of $d_i$ on each dyadic interval is small by Step~{\bf 2}. Hence $\prod_{h\leq i<j}(1+C d_i)\lesssim(\widetilde t_j/\widetilde t_h)^{\theta/2}$, and iteration gives $\sup_i\mathcal H_i\lesssim c+o_L(1)$. This improves the bound on the positive orders.

\vskip.2cm
\noindent{\bf 4.} \emph{The derivative in the third frame direction.}
At the same weights restricted to the direction $X$ and half the radii, let $\mathcal Z_i$ be the sum of the positive orders of $G_{1,i},G_{2,i}$. Replacing $E_i$ by $X$ in the numerator of the relative change costs $\Obig(\widetilde t_i^{-\nu_*})$ in this smaller norm by Step~{\bf 3}. Indeed the extra derivative costs $C\chi_i/(\sqrt L R_i)$ there and $\|u_i\|_i\lesssim\widetilde t_i^{-1/2}$.
In the smaller norm we bound the positive orders of $Xu_i$ by
\bse
\be
 C R_i\|X^2u_i\|_\infty+C R_i^2\sqrt{\widetilde t_i}/L
 \lesssim \chi_i\zeta \widetilde u_i+\widetilde t_i^{-\nu_*}
\ee
at walls $1,2$, using the third derivative estimate in Step~{\bf 1} of~\autoref{prop:three-initial-jets}. For the second term we used $\chi_i^2\leq L(\widetilde t_i/L^2)^\kappa$. Thus the logarithm estimate of Step~{\bf 3} gives
\be
 \mathcal Z_{i+1}\leq(\widetilde t_i/\widetilde t_{i+1})^\theta
 \bigl((1+C d_i)\mathcal Z_i+C\chi_i\zeta \widetilde u_i/\Gamma_i+C\widetilde t_i^{-\nu_*}\bigr).
\ee
Here the positive orders of $1/H_i$ cost $C\mathcal Z_i/\Gamma_i$. For $u_i XG_{A_i,i}$ we use the same weight difference at half the radius, increasing $M$ by a fixed factor if necessary. The term $d_{i,1}$ in~\eqref{eq:three-speed-loss} multiplies $\mathcal Z_i$, while the source contains the factor $\widetilde u_i$. At wall $3$ only the algebraic change enters. With $\lambda=\theta/2$, iteration and monotonicity of $\chi_i$ give
\be
 \frac{\mathcal Z_i}{\chi_i}
 \lesssim \frac{(\widetilde t_{i_0}/\widetilde t_i)^\lambda}{\chi_{i_0}}
 +\zeta\sum_{i_0\leq h<i}(\widetilde t_h/\widetilde t_i)^\lambda \widetilde u_h/\Gamma_h
 +\widetilde t_i^{-1/32}.
\ee
\ese
Indeed the sum of $d_i$ on each dyadic interval is small, and $\nu_*-\delta>\lambda$. This argument uses the norm of the derivative in the single direction $X$ only after all directions have been estimated in Step~{\bf 3}.

\vskip.2cm
\noindent{\bf 5.} \emph{The sign of the angular contribution.}
Fix a candidate entrance $j\leq m$, $j>i_0$. Work at $x_*$ and put $J_{A,i}=H_i X G_{A,i}$ for $A=1,2$. When $A_i=A$ the active coefficient is fixed in the dominant transfer. Writing $\Delta$ for the change to the next entrance, the product rule gives, up to the algebraic and discarded terms,
\bse
\be
 \Delta H_i=\tfrac12(Xu_i-u_i XG_{A,i}),\qquad
 \Delta J_{A,i}=\Delta H_i\,XG_{A,i},\qquad
 \Delta J_{3-A,i}=X\Delta H_i-\Delta J_{A,i}.
\ee
Consequently, for $i_0\leq i<j$,
\be
 J_{A,i}=\frac{\zeta}{2}
 \sum_{\substack{i_0\leq h<i\\ A_h=3-A}}(l_h-t_0)|u_h|+\mathcal E_{A,i},
 \qquad A=1,2 .
\ee
\ese
In particular the two leading sums have the same sign. The errors satisfy
\bse
\be
 |\mathcal E_{A,i_0}|\lesssim\sqrt{\widetilde t_{i_0}}/\chi_{i_0},\qquad
 |\Delta\mathcal E_{A,i}|\lesssim\sqrt{\widetilde t_i}
 \bigl(\Gamma_i d_i\mathcal Z_i/\chi_i+\widetilde t_i^{-1/32}\bigr).
\ee
For the initial estimate we used the bounded product at $i_0$. At walls $1,2$ we use $|X^\nu G_{A,i}|\lesssim R_i^{-\nu}\mathcal Z_i$ for $\nu=1,2$ and $|Xu_i|+U_i/R_i\lesssim\Gamma_i d_i$ by~\eqref{eq:three-speed-split}. These bounds cover both terms from $X(u_i XG_{A,i})$. Replacing $E_i$ by $X$ in $\Delta H_i$ costs $\Obig(\widetilde t_i^{-\nu_*})$ in the smaller norm, hence at most $C\widetilde t_i^{1/2-\nu_*}$ after one derivative. The algebraic changes, also at wall $3$, cost at most $C\ell_i\widetilde t_i^{2\nu_*-1/2}$ in the product before differentiation. For the weighted derivative $J_{A,i}$ this follows directly by writing $J_{A,i}=C_{3-A,i}XC_{A,i}$.

Put $m_D=\sum_{i\in\mathcal J_D,\ i_0\leq i<j}\widetilde u_i$ and $\mathcal S=\sum_D(m_D)^2$. Then
\be
 \sum_{\substack{i_0\leq i<j\\ A_i=1,2}} |u_i|\,|\mathcal E_{A_i,i}|
 \lesssim c+o_L(1)+(c+o_L(1))\zeta\mathcal S.
\ee
\ese
To see this, insert the estimate of Step~{\bf 4}. The initial term costs $o_L(1)$ by $\widetilde t_{i_0}\lesssim L^{16}$, $\chi_{i_0}\gtrsim\sqrt L$, $n_D\lesssim D^\delta$ and $\Gamma_i/\Gamma_h\lesssim(\widetilde t_i/\widetilde t_h)^{\lambda/2}$ for $i\geq h$. The last bound follows by iteration of Step~{\bf 1} with $c$ small. The terms with $\widetilde t_i^{-1/32}$ are summable since $2\delta<1/32$. The remaining sum is bounded by
\be
 C\zeta\sum_D
 \Bigl(\sum_{B\leq D}(B/D)^{\lambda/2}m_B\Bigr)
 \Bigl(\sum_{B\geq D}(D/B)^{1/2}m_B\Bigr)
 \sum_{\substack{i\in\mathcal J_D\\ i\geq i_0}}d_i .
\ee
Both geometric sequences are summable. Cauchy--Schwarz and Step~{\bf 2} give the stated estimate.

\vskip.2cm
\noindent{\bf 6.} \emph{The normal speeds and the growth of the radial variable.}
We compare the positive sum from Step~{\bf 5} with the earlier normal speeds. Set
\bse
\be
 \mathcal P=\sum_{\substack{i_0\leq h<i<j\\ A_i+A_h=3}}(l_h-t_0)|u_h u_i|.
 \qquad\text{Then}\qquad
 \mathcal S\lesssim\mathcal P+\log l_j .
\ee
Indeed, a dyadic interval containing an entrance to wall $3$ has only a bounded number of entrances. At that wall $\va^3-\va^2=\hsub/3$, so $y_i\lesssim1$ by the chamber inequalities. This holds throughout the interval by monotonicity of $\vatot$ before $l_i$ and $\vbtot\lesssim\vatot/(2+t)$ afterwards, by causality and the bound on $Y$. Apply Step~{\bf 2} of~\autoref{lem:weighted-entrances}. On every interval containing only entrances to walls $1,2$ these walls alternate since a reflection reverses the normal velocity and the next incoming velocity is negative by~\eqref{eq:uniform-entry}. The reflection law gives
\be
 u_{i+1}=u_i+(\vb^1+\vb^2)(l_i,x_*)+\text{error}.
\ee
\ese
The term $\vb^1+\vb^2$ is nonnegative by causality and the error is rapidly decreasing. Thus $\widetilde u_{i+1}\lesssim \widetilde u_i$ by~\eqref{eq:uniform-entry}. Pairing each index except the first with its predecessor bounds the sum for either wall by a constant plus a constant times the sum for the other. The square of $m_D$ is therefore bounded by a constant plus a constant times the product of the two sums. This product is controlled by the terms of $\mathcal P$ in the interval since $l_h-t_0\asymp D$.

We next show that the logarithm itself is controlled by the pairs. Integrate $\del_t\vatot=\vbtot$ using the final velocity at $l_j$. The integral of $-\del_w\vbtot$ has weight $\min(t,w)-t_0$. Up to rapidly decreasing errors its density is nonnegative and confined to wall $1$. By~\autoref{prop:single-wall-endpoints} a completed visit to wall $1$ has mass $|u_h|$ up to the reflection error, and its first moment about $t_0$ is the change in $\va_{\rm tot}^{\circ}$, hence $(l_h-t_0)|u_h|+\Obig(\widetilde t_h^{1/6}+\ell_h)$. Use the moment for visits starting before $t$ and the mass for the later ones. Since $\vatot\gtrsim\sqrt{2+t}$ by~\eqref{eq:ann-radial}, for dyadic $\widetilde t_{i_0}\leq D=2+t\leq\sqrt{\widetilde t_j}$ we obtain
\bse
\be
 1\lesssim\sqrt{\widetilde t_{i_0}/D}\,\widetilde t_{i_0}^\delta+
 \sum_{B\leq\widetilde t_j^{3/4}}\min(B/D,D/B)^{1/2}m_B .
\ee
Here the first term covers the initial value and all visits before $i_0$. The moment errors cost $\Obig(D^{-1/3+\delta})$. The endpoint and the later intervals cost at most $C\sqrt D\,(\widetilde t_j^{3/4})^{-1/2+\delta}$ by $\vbtot(l_j)\lesssim\widetilde t_j^{-1/2+\delta}$ and $n_B\lesssim B^\delta$. Both errors are absorbed for large $L$. Squaring and summing, using summability of the kernel on dyadic scales, gives
\be
 \log l_j\lesssim 1+\widetilde t_{i_0}^{2\delta}
          +\sum_{B\leq\widetilde t_j^{3/4}}(m_B)^2 .
\ee
\ese
This also holds for an empty range since $\log l_{i_0}\lesssim\widetilde t_{i_0}^{2\delta}$. The sum is bounded by $\mathcal V(D_j)$ for large $L$ since $\widetilde t_j^{3/4}<D_j$. To compare it with $\mathcal P$, note that $-G(w^1,\vb)=\vbtot$ and $-G(w^2,\vb)=\vbtot+\vb^1$ are comparable. Each decreases by $|u_i|$ at its own wall and is unchanged at both other walls, up to rapidly decreasing errors. Thus for $A_h=1,2$,
\bse
\be
 \sum_{\substack{h\leq i<j\\A_i=A_h}}|u_i|
 \lesssim
 \sum_{\substack{h<i<j\\A_i=3-A_h}}|u_i|+\vbtot(l_j)
\ee
up to a rapidly decreasing error at $h$. Multiply by $\widetilde t_h|u_h|$ and sum over $h$ in the indicated earlier intervals. The left side controls the squares for the two walls separately. On the right the pairs cost $C\mathcal P$ and the endpoint costs $C\widetilde t_j^{-1/2+\delta}(\widetilde t_j^{3/4})^{1/2+\delta}=o_L(1)$. Since $\xi_L^2\widetilde t_{i_0}^{2\delta}=o_L(1)$ and $\mathcal V(D_j)\lesssim i_0^2+\mathcal S$, we have proved
\be
 \xi_L^2\log D_j\lesssim 1+\xi_L^2 \mathcal V(D_j),
 \qquad \Gamma_j^2+\zeta\mathcal S\lesssim 1+\zeta\mathcal P .
\ee
\ese

\vskip.2cm
\noindent{\bf 7.} \emph{The lower bound for the product.}
We bound the signed sum of the first derivatives in Step~{\bf 1} without a factor $y_i$. At entrance $i\geq i_0$ put $z_*=\vatot(l_i,x_*)$ and $q_*=\va^1+\va^2$ there. The chamber inequalities give $q_*z_*\asymp\rho^2\asymp\widetilde t_i$, so $q_*\vbtot\lesssim1$ and $z_*(\vb^1+\vb^2)\lesssim1$ by the bound on $Y$. For $A_i=1,2$ we obtain
\bse
\be
 |X\vb(l_i,x_*)|_{\rm Eucl}
 \lesssim \sqrt\zeta(1+z_*|u_i|)+\widetilde t_i^{-1/8},
 \qquad z_*|u_i|\lesssim 1+n_{D_i/2}+n_{D_i}.
\ee
Indeed, put $p_* = z_*\mathbf 1-\va$. Taking its cross product with the null identity in Step~{\bf 3} of~\autoref{lem:three-common-angular} gives, up to rapidly decreasing errors,
\be
 Y X\vb=-G(\va,X\vb)\vb-\tfrac12\Omega_X\,p_*\times(\vbtot\mathbf 1-\vb).
\ee
\ese
The first term costs $C(L+i\ell_i)\widetilde t_i^{-1/2+\delta}$. The vectors in the cross product are the images of $\va,\vb$ by the same fixed linear map, so its norm is bounded by $C|\va\times\vb|\lesssim 1+z_*|u_i|$, since $|\vb^1|+|\vb^2|\lesssim |u_i|+\vb^1+\vb^2$. At wall $3$ the bounded $y_i$ suffices directly by Step~{\bf 1}.

For the second bound we may take $y_i$ large. On $\widetilde t_i/2\leq2+t\leq\widetilde t_i$ one has $\vatot(t)\asymp z_*$ by integrating $\del_t\vatot\lesssim\vatot/(2+t)$. Thus wall $3$ cannot occur there, even on part of a bounce, since $\va^3-\va^2\leq 2\hsub/3$ would imply $\vatot\lesssim\sqrt{\widetilde t_i}$. Both other heights are $\Obig(q_*)$. The preceding alternating speeds on this interval have modulus at least $|u_i|$ up to rapidly decreasing errors by the same reflection law. Each free flight, or its part in this interval, therefore lasts at most $Cq_*/|u_i|$ by the height equation for the next wall. For a bounce ending in this interval the displacement formula of~\autoref{prop:single-wall-endpoints} gives $(r_h-l_h)|u_h|\lesssim\widetilde t_i^{1/6}+\ell_i\lesssim q_*$, also if it starts earlier, by~\eqref{eq:position-passage}. Summing the durations proves the bound, using only observations up to $l_i$.

Let $\sigma$ be the sign of $H_{i_0}$ and put
\bse
\be
 H_i^\circ=\sigma\Bigl(H_{i_0}+\tfrac12\sum_{\substack{i_0\leq h<i\\A_h=1,2}} Xu_h\Bigr),
 \qquad k_i=\sigma H_i-H_i^\circ .
\ee
The signed identity of Step~{\bf 1} and the preceding Euclidean bound give $\bigl|H_i^\circ-|H_{i_0}|\bigr|\lesssim c\Gamma_i+o_L(1)$, using~\eqref{eq:three-local-count}. Put $\Phi(k)=(|H_{i_0}|+k)^2$. Choose $c$ small compared with $c_*$. Then $\Phi'(k_i)/(\sigma H_i)$ lies between $1$ and $3$ on the preceding entrances. At walls $1,2$ we have
\be
 k_{i+1}-k_i=\frac{|u_i|}{2\sigma H_i}J_{A_i,i}
                +\Obig(\widetilde t_i^{-\nu_*}).
\ee
\ese
At wall $3$ only the error occurs. Convexity, Step~{\bf 5} and the comparison of the two sums give
\be
 \Phi(k_j)\geq |H_{i_0}|^2+c_0'\zeta\mathcal P-C(c+o_L(1))(1+\zeta\mathcal S)
 \geq c_1'\Gamma_j^2
\ee
with $c_0',c_1'>0$ independent of $c_*$. Indeed the errors of size $\widetilde t_i^{-\nu_*}$ remain summable after multiplication by $\Phi'(k_i)$ since $|H_i|\lesssim\widetilde t_i^{4\delta}\ell_i^4$. The constants of the errors may depend on $c_*$. We take $c_*$ small before $M,c,L$. The increments of $k_i$ are $o_L(1)$ by Step~{\bf 3} since $U_i/R_i\lesssim1/\chi_i$. Thus $|H_{i_0}|+k_j$ is still positive, using the lower bound at $j-1$. Subtracting $|H_{i_0}|-H_j^\circ$ improves $\sigma H_j\geq c_*\Gamma_j$. This closes the induction for every fixed $m$.

\vskip.2cm
\noindent{\bf 8.} \emph{The signed sum and the unfinished bounce.}
The factorial comparison of Step~{\bf 4} of~\autoref{prop:three-initial-jets} gives the derivative bounds in~\eqref{eq:three-block-jets} below $J(l_i)$, since the radius in each fixed field is $R_i\sqrt L/\chi_i=\omega_i\sqrt{L/\widetilde t_i}$. For the tail use~\eqref{eq:last-window} on $C_i$ and its first two derivatives. In the quotient formulas a product contributing above $J(l_i)$ either contains such a tail or has a positive order on another factor. For the square of the first derivative we use $\|\ehat C_i\|_+\leq z(l_i)\|\ehat\ehat C_i\|$. These products are negligible since the positive part of $1/C_i$ costs $\Obig(z(l_i)\ell_i^2\widetilde t_i^p)$ and $\|\ehat^\nu C_i\|\lesssim\widetilde t_i^{\nu_*+\nu/2}$ for $\nu=1,2$ by the same comparison. This proves~\eqref{eq:three-weak-input}. Also $U_i\|\ehat\log|C_i|\|_\infty\lesssim1/\sqrt L$ gives~\eqref{eq:three-signed-zero-cut} by summation with $|1/C_i|\lesssim\ell_i$.

We differentiate the signed identity of Step~{\bf 1} at the common radius $z(l_j)$ on the ball at $l_j$. Since $\|\ehat f_i\|\lesssim\ell_i$ and $\|f_i\|\lesssim\ell_i/\sqrt{\widetilde t_i}$, we have
\bse
\be
 \Bigl\|\sum_{i<j}\ehat\bigl(\mathcal D_i I_i(r_i)\bigr)\Bigr\|
 \lesssim \widetilde t_j^{\nu_*+1/2}
          +\sum_{i<j}\ell_i\widetilde t_i^{\nu_*}
 \lesssim\widetilde t_j^{\nu_*+1/2}.
\ee
At an observed exit we can add the last term directly since $\|\ehat\ehat f_j\|\lesssim\ell_j\sqrt{\widetilde t_j}$ by the quotient rule. Otherwise for $l_j\leq w\leq v$ in the last bounce we add only $\ehat(\mathcal D_j I_j(w))$. By~\eqref{eq:three-stop-identity} and Step~{\bf 3} of~\autoref{prop:three-weak-transfer}, on the observation ball at $z(v)$ we have
\be
 \|\ehat(\mathcal D_j I_j(w))\|
 \lesssim \sqrt{\widetilde t_j/L}\,\sqrt{\widetilde t_j}\ell_j^2
             +\widetilde t_j^{p-1/2+\delta}\ell_j^3 .
\ee
\ese
The first term comes from differentiation of the frozen field. Here $\|\ehat I_j(w)\|\lesssim\sqrt{\widetilde t_j}\ell_j^2$ by Step~{\bf 3} of~\autoref{prop:three-weak-transfer}, which also gives~\eqref{eq:three-quadratic-partial} directly from~\eqref{eq:three-weak-input}. At any earlier observation there is again at most one partial integral. Restriction thus gives $H(v)\lesssim (2+v)^{p-1/2+\delta}({\log v})^3$ in~\eqref{eq:impulse-gradient-sum}. Step~{\bf 4} of~\autoref{prop:three-weak-transfer} and the signed estimate of~\autoref{lem:three-quadratic} now give the nonlinear improvement, including the change of cutoff at each observed exit.

\vskip.2cm
\noindent{\bf 9.} \emph{First variation.}
Keep $X$ and the weights fixed when varying the fields. In $\mathcal H_i$ replace the fields by their variations, in particular $G_{A,i}$ by $C_{A,i}'/C_{A,i}$, and use the full norms, multiplying the separate frame and inverse frame term by $\widetilde t_i^{\nu_*}$. Denote the result by $\mathcal N_i$ and its restriction to the actual next weights, keeping $\widetilde t_i^{-\nu_*}$, by $\widetilde{\mathcal N}_i$. Define $\widetilde{\mathcal H}_i$ likewise using the original positive sums and write $\Delta_i=\mathcal H_i-\widetilde{\mathcal H}_i$. Step~{\bf 3} applies directly with the actual next weights. Summing before dropping the weight difference gives
\bse
\be
 (1-C/M)\sum_{\substack{i\in\mathcal J_D\\ i_0\leq i<m}}\Delta_i
 \leq\sup_i\mathcal H_i+C\sum_{\substack{i\in\mathcal J_D\\ i\geq i_0}}d_i\lesssim1
\ee
for $m$ entrances. At walls $1,2$ the only spatial derivative of a varied coefficient in the relative change is in $u_i E_iG_{A,i}'$. The weights are fixed by the reference solution. Thus~\eqref{eq:three-speed-split} and the weight difference in Step~{\bf 2} bound its cost by $C d_i\mathcal N_i+(C/M)(\mathcal N_i-\widetilde{\mathcal N}_i)$. A variation of $E_i$ or $1/H_i$ instead costs $C(d_i+\Delta_i/M)\mathcal N_i$ by Step~{\bf 3}. For $E_i'$ the extra weight on the frame pays for $\chi_i/\sqrt L$. The frame transfer has no spatial term, so this weight costs only $C\widetilde t_i^{\nu_*}\ell_i/\sqrt{\widetilde t_i}$ on its homogeneous increment, besides the change of weight itself. In the spatial term of $F_i$ we vary the frame, $1/C_i$ or the differentiated logarithm in~\eqref{eq:three-speed-full}. Their combined cost is at most $C\widetilde t_i^{-\kappa/2}\mathcal N_i$ at all three walls. Indeed $C_i^{\prime}/C_i$ satisfies the same derivative estimate with $\mathcal N_i$ in place of $\mathcal H_i$. In the algebraic terms the factors from $F_i$ and division by an inactive coefficient cost at most $\widetilde t_i^{2\nu_*}$ together, multiplied by $C\ell_i/\sqrt{\widetilde t_i}$ unless the velocity varies. The terms with $u_i'$ and the varied discarded errors have the polynomial bounds of Step~{\bf 2} of~\autoref{prop:three-both-start}. Differentiating the logarithm of one plus the relative increment therefore gives, for some fixed $\gamma_3$,
\be
 (\widetilde t_i/\widetilde t_{i+1})^{\nu_*}\mathcal N_{i+1}\leq\widetilde{\mathcal N}_i+(C/M)(\mathcal N_i-\widetilde{\mathcal N}_i)
       +C(d_i+\Delta_i)\mathcal N_i+C_L\varepsilon\widetilde t_i^{\gamma_3}.
\ee
\ese
After dividing by $\widetilde t_i^{\nu_*}$ we iterate for $\mathcal N_i/\widetilde t_i^{\nu_*}$. Since $\sum_{i_0\leq i<j}(d_i+\Delta_i)\lesssim {\log l_j}$, iteration costs at most a fixed power of $\widetilde t_j$. This also absorbs the weight $\widetilde t_j^{\nu_*}$ when recovering $F_j'$. Step~{\bf 3} of~\autoref{prop:three-both-start} gives the remaining conclusions. For $j<i_0$ one has $\xi_L^2\log D_j=o_L(1)$, so Step~{\bf 6} proves the assertion with $\log D$ in all cases. Finally the incoming speed bound~\eqref{eq:uniform-entry} and the normal evolution imply that every completed passage is reflected. The proof of~\autoref{cor:logarithmic-bounce-count} gives $n_D\lesssim({\log D})^{\beta/2}$, including one possible unfinished passage. This proves~\eqref{eq:three-local-count} throughout~\eqref{eq:three-longer-log}. For $0<\beta<1$, the bound with $\log D$ follows from $\xi_L({\log D})^{\beta/2}/\sqrt{1+\xi_L^2\log D}\lesssim\xi_L^{1-\beta}$ uniformly in $D$.
\end{proof}

\paragraph{The number of returns and the incoming speeds.}
In~\eqref{eq:three-local-count} each entrance contributes one to the numerator. In the denominator an earlier entrance contributes through its normal speed. The distinction matters during a long alternation between walls $1$ and $2$. We compare the number of flights on the current time interval with the sum of the incoming speeds on the preceding interval.

\begin{proposition}[Number of entrances compared with the earlier normal speeds]\label{prop:three-count-growth}
On the bootstrap interval of~\autoref{subsec:three-quadratic}, take the logarithmic thickness in~\eqref{eq:single-ridge-law} with $\beta>0$. Without assuming~\eqref{eq:three-local-count}, one has, for every occupied dyadic interval,
\bse
\bel{eq:three-return-mass}
 n_D^2\lesssim 1+({\log D})^{\beta/2}
                  \sum_{i\in\mathcal J_{D/2}}\widetilde u_i ,
\ee
\bel{eq:three-count-growth}
 \frac{\xi_L n_D}{\sqrt{1+\xi_L^2\mathcal V(D)}}
 \lesssim \xi_L+
 \frac{({\log D})^{\beta/4}}{(\xi_L^{-2}+\mathcal V(D))^{1/4}}
 \lesssim \xi_L+({\log D})^{(\beta-1)/4} .
\ee
\ese
These estimates include the last entrance, even if the corresponding exit has yet to occur.
\end{proposition}
\phantomsection\label{rates:use:17933}

\begin{proof}
\noindent{\bf 1.} \emph{The current interval.}
Write $j=\min\mathcal J_D$, $z=\vatot(l_j,x_*)$ and $y=z/\sqrt D$. By the radial bounds and $\vbtot\lesssim\vatot/(2+t)$, the total position is comparable to $z$ on the observed portion of $[D/2,2D]$ in the variable $2+t$. For bounded $y$ the short interval count of~\autoref{lem:weighted-entrances} gives $n_D\lesssim1$. We may therefore take $y$ large. Then $D/2>2+t_0$ by initial compactness, and wall $3$ is absent throughout this interval, as in Step~{\bf 7} of~\autoref{prop:three-block-entrances}. There we also have $\va^1+\va^2\asymp D/z$.

The successive walls alternate. Up to rapidly decreasing errors, $|u_i|$ decreases by $\vb^1+\vb^2\geq0$ at each step. These errors are negligible relative to the lower bound~\eqref{eq:three-log-speed}. From one exit to the next entrance the height of the next wall decreases by at least $cD/z$, since $\hsub=O(D^{1/6})$ and $y\lesssim({\log D})^{\beta/2}$. Its speed during the free flight is at most $C|u_j|$. The $n_D-1$ such flights therefore give $n_D\lesssim1+z|u_j|$.

\vskip.2cm
\noindent{\bf 2.} \emph{The preceding interval.}
On $D/2\leq 2+t\leq\widetilde t_j$ each preceding incoming speed has modulus at least $|u_j|/2$. Every free flight or part thereof has length at most $CD/(z|u_j|)$ by the same height equation. The same bound holds on a bounce, by the displacement bound $(r_i-l_i)|u_i|\lesssim D^{1/6}+{\log D}$ used in Step~{\bf 7} of~\autoref{prop:three-block-entrances}. For a bounce straddling $D/2$, \eqref{eq:position-passage} first gives $\widetilde t_i\gtrsim D^{5/7}$, so the displacement error is still rapidly decreasing in $D$. Then~\eqref{eq:three-log-speed} gives $r_i-l_i\lesssim D^{2/3}({\log D})^{3\beta/2}=o(D)$. This bounce costs at most one extra interval. Since $j$ is the first index in its block, this gives
\be
 z|u_j|\lesssim 1+n_{D/2},\qquad
 \sum_{i\in\mathcal J_{D/2}}\widetilde u_i
 \gtrsim n_{D/2}\sqrt D\,|u_j| .
\ee
For $n_D$ larger than a fixed constant the last quantity is at least $c n_D^2/y$. This proves~\eqref{eq:three-return-mass}. The preceding sum is at most $\sqrt{\mathcal V(D)}$. Finally, the radial integration in Step~{\bf 6} of~\autoref{prop:three-block-entrances} gives ${\log D}\lesssim\xi_L^{-2}+\mathcal V(D)$. That integration uses only the mass and first moment of completed reflections, the radial bounds and~\eqref{eq:position-count}, independently of the induction on the derivatives of the wall coefficients. For the initial range $\widetilde t_j\lesssim L^{16}$ the same bound follows from $\xi_L\lesssim L^{-1/2}$. This proves~\eqref{eq:three-count-growth}.
\end{proof}

\begin{lemma}[Incoming speeds and their derivatives on successive alternations]\label{lem:three-speed-sums}
On the bootstrap interval of~\autoref{subsec:three-quadratic}, take the logarithmic thickness in~\eqref{eq:single-ridge-law} with $\beta>0$. Fix any last entrance $m\geq i_0$ and use $X,\zeta,\Gamma$ from Step~{\bf 1} of~\autoref{prop:three-block-entrances}. For $\mathcal I_D=\mathcal J_D\cap[i_0,m]$ and the two terms in~\eqref{eq:three-speed-loss}, one has, independently of~\eqref{eq:three-local-count},
\bse
\bel{eq:three-speed-squares}
 \sum_{D\leq D_m}\Bigl(\sum_{i\in\mathcal I_D}d_{i,0}\Bigr)^2
 \lesssim \log\bigl(1+\zeta\mathcal V(2D_m)\bigr)+o_L(1),
\ee
\bel{eq:three-speed-signed}
 \sum_{i\in\mathcal I_D}d_{i,1}
 \lesssim D^{\delta-\kappa/2}+
 \frac1{\Gamma(D)}\max_{j\in\mathcal I_D}
 \Bigl|\sum_{\substack{i\in\mathcal I_D,\ i\leq j\\ A_i=1,2}}Xu_i(x_*)\Bigr|
 \qquad(\mathcal I_D\ne\varnothing).
\ee
\ese
For $i_0\leq k\leq j\leq m$, including a last entrance without an observed exit, one has
\bel{eq:three-speed-total}
 \sum_{i=k}^j(d_{i,0}+d_{i,1})
 \lesssim \sqrt{\bigl(1+\log(\widetilde t_j/\widetilde t_k)\bigr)\log(2+\ell_j)}
             +\ell_j^{(\beta-1)/4} .
\ee
\end{lemma}
For $2<\beta<5$ the sum in~\eqref{eq:three-speed-total} is $o(\ell_j)$. Step~{\bf 4} leaves the alternations on a shorter interval of logarithmic time to be estimated.

\begin{proof}
\noindent{\bf 1.} \emph{The two losses on one interval.}
Stop all sums at $m$. Put $s_D=\sum_{i\in\mathcal J_D}\widetilde u_i$ and $\pi_D=\sqrt\zeta/\Gamma(D)$. The proof of~\autoref{prop:three-count-growth} gives $s_D\lesssim 1+s_{D/2}$. Indeed for large $n_D$ we have $n_D\lesssim 1+n_{D/2}$ and each current speed is at most twice the first, whereas every preceding speed on $[D/2,D)$ is at least half the first, before multiplication by $\sqrt{\widetilde t_i}$. Both intervals then contain only walls $1,2$. Hence $\pi_D s_D\lesssim1$ and
\bse
\be
 \sum_{i\in\mathcal I_D}d_{i,0}\lesssim\pi_D s_D+D^{\delta-\kappa/2},
 \qquad
 (\pi_D s_D)^2=\frac{\Gamma(2D)^2}{\Gamma(D)^2}-1
 \lesssim\log\frac{\Gamma(2D)}{\Gamma(D)} .
\ee
This proves~\eqref{eq:three-speed-squares} by summation, since $\kappa/2>\delta$ and $\widetilde t_{i_0}\geq L^8$.

If wall $3$ occurs, $n_D$ is bounded and differencing the partial sums gives~\eqref{eq:three-speed-signed}. Otherwise the two walls alternate. Both reflections preserve $\vb^1+\vb^2$. Differentiating at fixed times, for the first index $p$ of $\mathcal I_D$ we obtain
\be
 Xu_i=Xu_p+(i-p)X(\vb^1+\vb^2)(l_p)+O(D^{-N})\qquad (N>0).
\ee
\ese
Here we used the differentiated reflection law and~\eqref{eq:position-count}. The affine expression at $x_*$ changes sign at most once, so the sum of its absolute values is at most three times the maximum absolute partial sum. This proves~\eqref{eq:three-speed-signed}.

\vskip.2cm
\noindent{\bf 2.} \emph{An alternation with both endpoints observed.}
In the rest of the proof we work at $x_*$. Write $a_{\Sigma,i}=\vatot(l_i)$, $a_{12,i}=(\va^1+\va^2)(l_i)$ and $b_{\Sigma,i}=\vbtot(l_i)$. For any consecutive alternation from $p$ through $r$, including just a part of a longer one, we claim that
\bse
\bel{eq:three-speed-string}
 r-p+1\lesssim 1+a_{\Sigma,p}|u_p|+a_{\Sigma,r}|u_r|+\sum_{i=p}^r\widetilde u_i .
\ee
Put $h=r-p+1$, $U=|u_p|$ and $d=(\vb^1+\vb^2)(l_p)$. We may take $h$ large. The constraint gives
\be
 (\vb^1-\vb^2)^2=4d b_{\Sigma,p}-3d^2+2G(\vb,\vb)\qquad\text{at }l_p .
\ee
\ese
For both walls, causality gives $U^2\lesssim db_{\Sigma,p}$. Combining~\eqref{eq:three-log-speed} with $b_{\Sigma,p}\lesssim\widetilde t_p^{-1/2}\ell_p^{\beta/2}$ gives $d\gtrsim\widetilde t_p^{-1/2}\ell_p^{-7\beta/2}$. The change of $d$ on the whole string is rapidly decreasing in $\widetilde t_p$ by~\eqref{eq:position-count}. Since $d\lesssim b_{\Sigma,r}\lesssim\widetilde t_r^{-1/2}\ell_r^{\beta/2}$, $\widetilde t_r$ is bounded by $\widetilde t_p$ times a fixed power of $\ell_p$. Thus $u_i=-U+(i-p)d$ up to rapidly decreasing errors, uniformly in $h$. Since $u_r<0$, we have $hd\lesssim U$. Now $d\ll U$ and $G(\vb,\vb)$ is rapidly decreasing at entry, so the constraint gives $U^2\asymp d b_{\Sigma,p}$ for either incoming wall.

If $a_{\Sigma,p} U$ exceeds a small fixed multiple of $h$, the claim follows. Otherwise $a_{\Sigma,p} d$ is small, so $1\lesssim Y(l_p)\lesssim a_{\Sigma,p} d+a_{12,p} b_{\Sigma,p}$ gives $a_{12,p} b_{\Sigma,p}\gtrsim1$. During a sufficiently small fixed fraction of the first $h-1$ transfers, $|u_i|\asymp U$ and $b_{\Sigma,i}\asymp b_{\Sigma,p}$. Indeed $b_{\Sigma,p}\gtrsim hU$ and each change costs $O(U)$. Each intervening free flight lasts at least $c a_{12,p}/U$. The two wall heights sum to $\va^1+\va^2$, which is nondecreasing by causality, and both switching levels are $o(a_{12,p})$ by the preceding time comparison and $a_{12,p}\gtrsim\sqrt{\widetilde t_p}\ell_p^{-\beta/2}$. The free speed at the next wall is at most $CU$. Integrating $\vbtot$ over these flights gives $a_{\Sigma,r} U\gtrsim h a_{12,p} b_{\Sigma,p}\gtrsim h$. This suffices if $|u_r|\geq U/2$. Otherwise $d\asymp U/h$, hence $b_{\Sigma,p}\asymp hU$ and $h a_{12,p} U\gtrsim1$. In the second half of the same initial fraction we have $\widetilde t_i\gtrsim h a_{12,p}/U$ and $\widetilde u_i\gtrsim\sqrt{h a_{12,p} U}\gtrsim1$. This proves~\eqref{eq:three-speed-string}.

\vskip.2cm
\noindent{\bf 3.} \emph{Summation between two observed entrances.}
Enlarge $[k,j]$ to the dyadic intervals from $D_k$ through $D_j$, stopping at $j$. For each occupied $D$ in this range split the history from $D_k$ through $D$ at visits to wall $3$. There are at most a bounded number of such visits per dyadic interval. At the start $p$ of an alternation just after wall $3$, $a_{\Sigma,p}|u_p|\lesssim1$. Indeed if $y_p$ is large, wall $3$ is absent on $[D_p/2,\widetilde t_p]$, so the preceding dyadic interval is empty and Step~{\bf 2} of~\autoref{prop:three-count-growth} applies. For bounded $y_p$ the claim follows from $\widetilde u_p\lesssim1$.

At the end $r$ followed by wall $3$, the outgoing velocity satisfies $\vb^3\leq\vb^2$ up to a rapidly decreasing error by free evolution to that entrance. Causality gives $|\vb^2|\lesssim\sqrt{d\vbtot}$, so $\vbtot\lesssim d$ there. Reflecting back gives $|u_r|\lesssim d$, hence $a_{\Sigma,r}|u_r|\lesssim1$ by the bound on $Y$ in Step~{\bf 7} of~\autoref{prop:three-block-entrances}. At the two ends of the observed range we keep the endpoint terms in~\eqref{eq:three-speed-string}. The same geometric argument bounds each by $C(1+n_D+n_{D/2})$ in its interval $D$, using only the preceding half interval. Thus
\bse
\be
 \sum_{D_k\leq B\leq D}n_B\lesssim
 \sum_{D_k\leq B\leq D}(1+s_B)+n_{D_k/2}+n_{D_k}+n_D+n_{D/2}.
\ee
We sum by parts with the nonincreasing weights $\pi_D$. For $\zeta=0$ both losses are summable directly. Otherwise~\eqref{eq:three-return-mass} and $s_{D/2}\leq\sqrt{\mathcal V(D)}$ give
\be
 n_D+n_{D/2}\lesssim 1+({\log D})^{\beta/4}\pi_D^{-1/2},
 \qquad \pi_D\lesssim ({\log D})^{-1/2}
\ee
\ese
by the radial estimate used in~\eqref{eq:three-count-growth}. The fixed left endpoint costs $O(1+\ell_k^{(\beta-1)/4})$. For the other endpoint on $2^\mu\leq{\log D}<2^{\mu+1}$ we obtain $O(2^{\mu(\beta-1)/4})$, since $(\pi_D-\pi_{2D})/\sqrt{\pi_D}\leq2(\sqrt{\pi_D}-\sqrt{\pi_{2D}})$. Here we set the weight after the last interval to zero. Empty intervals contribute no difference. For $\beta=1$ the number of such groups is $O(1+\log(\ell_j/\ell_k))$, absorbed by the square root in~\eqref{eq:three-speed-total}. Finally $\sum_{D_k\leq D\leq D_j}\pi_D(1+s_D)$ is bounded by the same square root by Cauchy--Schwarz, Step~{\bf 1} and $\mathcal V(2D_j)\lesssim\ell_j^{1+\beta}$. This bounds the weighted count. Inserting $|Xu_i|\lesssim\sqrt\zeta+\widetilde t_i^{-1/4}$ from Step~{\bf 1} of~\autoref{prop:three-block-entrances} into~\eqref{eq:three-speed-loss} proves~\eqref{eq:three-speed-total}.

\vskip.2cm
\noindent{\bf 4.} \emph{Recovery of the radius.}
For $j>i_0$ let $k$ be the last index before $j$ with $\omega_k=1$, or $i_0$ if there is none. For $\omega_j<1$ the recursion in Step~{\bf 2} of~\autoref{prop:three-block-entrances} gives
\bse
\bel{eq:three-speed-recovery}
 \Psi_{kj}\omega_j\geq\omega_k-M\sum_{k\leq i<j}\Psi_{ki}d_{i,0},
 \qquad \Psi_{ki}=(\widetilde t_k/\widetilde t_i)^\theta
 \exp\Bigl(M\sum_{k\leq h<i}d_{h,1}\Bigr).
\ee
Indeed $\Psi_{k,i+1}\omega_{i+1}=\Psi_{ki}\omega_i e^{-M d_{i,0}/\omega_i}$ and $e^{-x}\geq1-x$. For $2<\beta<5$ and a sufficiently large $C_M$, \eqref{eq:three-speed-total} yields $\Psi_{ki}\leq(\widetilde t_k/\widetilde t_i)^{\theta/2}$ whenever $\log(\widetilde t_i/\widetilde t_k)\geq C_M\ell_i^{(\beta-1)/4}$. Summing geometrically, since $\sum_{i\in\mathcal I_D}d_{i,0}\lesssim1$, we obtain
\bel{eq:three-speed-far}
 \sum_{\substack{k\leq i<j\\ \log(\widetilde t_i/\widetilde t_k)\geq C_M\ell_i^{(\beta-1)/4}}}
 \Psi_{ki}d_{i,0}\lesssim e^{-c_M\ell_k^{(\beta-1)/4}} .
\ee
\ese
No exit after $l_j$ has been used. It remains to control $\Psi_{kj}$ and the sum in~\eqref{eq:three-speed-recovery} on shorter intervals. For these weights a uniform bound $\omega_i\geq\omega_*>0$ would itself imply $\pi_D\#\mathcal I_D\lesssim 1+M^{-1}\log(1/\omega_*)$. Indeed, between the first and last entrances in $\mathcal I_D$ the time factor is at most $2^\theta$, while~\eqref{eq:three-speed-angle} gives $d_i\geq d_{i,0}+d_{i,1}\gtrsim\pi_D$ at walls $1,2$. An interval containing an entrance to wall $3$ already has bounded count.
\end{proof}

\subsection{Continuation from the observed wall integrals}
At a free time we sum the derivatives of the completed wall integrals with their signs. During a bounce we include only the integral up to the observation. The amplitude of shear and torsion is compared with $\Xi_{\vS}$ from~\autoref{def:pointwise-rolling-regime}. The differentiated sum is compared separately with the first line of~\eqref{eq:velocity-shifts}. For the nonlinear argument with logarithmic ridge thickness,~\autoref{prop:three-first-only} below avoids this differentiated sum altogether.

\begin{proposition}[Continuation in dimension $3$ from the observed wall integrals]\label{prop:three-functional-growth}
Take $n=3$. Work on a provisional interval with the energy and free velocity estimates of~\autoref{subsec:three-quadratic}, the transfer~\eqref{eq:upper-transfer} with summable errors through one derivative and the geometric margins for continuation in~\autoref{subsec:existence-statement}. We use these estimates for the chosen rolling triple, with the provisional amplitude $\Xi_{\vS}$ for the growing components. We require $1=o(\Xi_{\vS})$, $\Xi_{\vS}(v)\lesssim(2+v)^p$ and $z(v)(2+v)^p=o(1)$, where $p$ is as in~\eqref{eq:velocity-shifts}. In~\eqref{std-rolling-high} the amplitude is $\Xi_{\vS}=\deltab\hder$. Here we use the full first line of~\eqref{eq:velocity-shifts}.

Write $\mathcal D_i=\mathcal D_{A_i,l_i}$, $f_i=-u_i/C_i$ and $v_i=\min(v,r_i)$, with $v_i=v$ if the exit has yet to occur. In sums over entrances include only reflected passages or the last observed passage, as in~\eqref{eq:observed-fraction}. Direct passages contribute summable errors. Use the Gevrey norm at $z(v)$ on $\Mcal_v$ for quantities observed at $v$ and at $l_i$ for entrance data. Let $\Pi$ delete $\vS_1{}^2,\vT^1{}_{23}$, keeping all other components. Define $M_\perp$ by inserting $\Pi$ before the sum defining $M$ below. Put
\bse
\bel{eq:three-observed-free}
 M(t)=1+\sup_{\substack{t_0\leq v\leq t\\v\ {\rm free}}}
 \Bigl\|\sum_{r_i\leq v}\mathcal D_i f_i\Bigr\|_{L^\infty(\Mcal_v)},
\ee
\bel{eq:three-observed-phase}
 M_{\rm obs}(v)=1+\Bigl\|\sum_{l_i\leq v}\mathcal D_i I_i(v_i)\Bigr\|_{L^\infty(\Mcal_v)} .
\ee
\ese
Use $H(v)$ from~\eqref{eq:impulse-gradient-sum}, which places one more derivative on the same sum and takes the supremum over earlier observations on the current ball. Suppose $\sum_{l_i\le t}\|f_i\|=o_L(1)$ and $\|I_i(v_i)\|\lesssim\|f_i\|$ on the observed portions, up to summable rapidly decreasing errors.
\bei
\item At free times one has
\bel{eq:three-free-comparison}
 1+\sup_{\substack{t_0\leq v\leq t\\v\ {\rm free}}}
       \|(\vS,\vT)(v)\|\asymp M(t).
\ee
\item The nonlinear Gevrey estimates and the continuation conclusion of~\autoref{prop:three-weak-transfer} follow with the same $\Kmax$ if, uniformly on the provisional intervals,
\bel{eq:three-functional-tests}
 \sum_{l_i\leq t}\|f_i\| M_\perp(l_i)=o_L(1),\qquad
 \sup_{t_0\leq v\leq t}\frac{M_{\rm obs}(v)}{\Xi_{\vS}(v)}=o_L(1)
\ee
and the following estimate holds at every observation $v$
\bel{eq:three-functional-second}
 H(v)+\sum_{l_i\leq v}M_\perp(l_i)\|\ehat I_i(v_i)\|
      +(2+v)\max_{l_i\le v}\|\ehat(C_i I_i(v_i))\|
 =o_L(1)(2+v)^p .
\ee
Here an empty maximum is zero. One can omit the last term outside the current bounce and take just its current index during a bounce.
\eei
\end{proposition}
\phantomsection\label{rates:use:18084}
The first variation requires its own bound~\eqref{eq:three-weak-var}. We vary the transfer at fixed times before taking any supremum.

\begin{proof}
\noindent{\bf 1.} \emph{The signed sum at free times.}
The positive orders of $F=(\vS,\vT,P,P^{-1})$ cost $\Obig(z(v)(2+v)^p)=o_L(1)$ by the first line of~\eqref{eq:velocity-shifts} and the tail estimate~\eqref{eq:velocity-full-tail}. At order zero we restrict each increment to $\Mcal_v$ before summing. The transfer~\eqref{eq:upper-transfer} gives
\be
 \Bigl\| F(v)-F(t_0)-\sum_{r_i\leq v}\mathcal D_i f_i\Bigr\|_{L^\infty(\Mcal_v)}
 \lesssim 1+\sum_{r_i\leq v}\|f_i\|\,\|F(l_i)\|_{L^\infty(\Mcal_{l_i})}.
\ee
Indeed $\|\exp(f_i L_i)-\Id\|\lesssim\|f_i\|$, and direct passages and discarded errors have summable contributions. Since $\sum_i\|f_i\|=o_L(1)$, we can absorb the last sum after taking the supremum over free times. The reverse bound follows from the same inequality and the frame bounds. This proves~\eqref{eq:three-free-comparison}.

The same argument applies after projection. In fact $L_i=L_i\Pi$ for every wall. After factoring out the active coefficient, the symmetry terms in~\eqref{Sdom} use only $\vS_1{}^3$ as shear input. The gravitational terms involve no $\vT^1{}_{23}$ as input since the shear indices are strictly ordered and the traces have a repeated index. In~\eqref{Tdom} the upper index of a torsion input from the last algebraic term is at least $2$. In the other two terms an input $\vT^1{}_{23}$ would require equal lower indices in the output, which vanishes by antisymmetry. The frame equations act on the frame and its inverse separately. Consequently
\bel{eq:three-transfer-projection}
 (e^{I L_i}-\Id)F=(e^{I L_i}-\Id)\Pi F,\qquad
 \|\Pi F(l_i)\|_{L^\infty(\Mcal_{l_i})}\lesssim M_\perp(l_i).
\ee
Here one restores the constant diagonals when applying the matrix exponential. By~\eqref{eq:spatial-impulse-operator}, $\Pi\mathcal D_i$ involves only $\ve_2$ at wall $1$, only $\ve_1$ at wall $2$, and $\ve_1,\ve_2$ at wall $3$. Thus the third frame derivative drops out of the first test, even across a change of wall. It still enters the second test.

At the observation time the same calculation with $I_i(v_i)$ bounds the total algebraic change by the first sum in~\eqref{eq:three-functional-tests}, up to rapidly decreasing errors. In particular the components in~\autoref{lem:three-protected-quadratic}, including the frame and its inverse, change by $o_L(1)$. For the growing components we obtain $C M_{\rm obs}(v)$, so the second test improves their provisional amplitude. This uses the value of $\Xi_{\vS}$ at $v$ only.

\vskip.2cm
\noindent{\bf 2.} \emph{The differentiated sum.}
In differentiating~\eqref{eq:upper-transfer} keep $\ehat(\mathcal D_i I_i)$ intact. The derivative of the frozen field is already included in this expression. The derivative of the exponential is $e^{I_iL_i}L_i\ehat I_i$, so it acts only on $\Pi F(l_i)$. Its norm there is bounded using~\eqref{eq:three-transfer-projection} and the positive-order estimate in Step~{\bf 1}. Telescoping gives
\be
 \|\ehat F(v)\|\lesssim 1+H(v)+
 \sum_{l_i\leq v}\bigl(M_\perp(l_i)\|\ehat I_i(v_i)\|
              +\|f_i\|\,\|\ehat F(l_i)\|\bigr).
\ee
Here the last norm is taken at entry. Divide by $(2+v)^p$ and take a supremum. The ratio $(2+l_i)^p/(2+v)^p$ is at most one, so the last sum is absorbed. This proves $\|\ehat F(v)\|=o_L(1)(2+v)^p$. We have used the actual $I_i$ in $H$. There is no second differentiation of a first-order remainder.

\vskip.2cm
\noindent{\bf 3.} \emph{The velocity and position.}
The free estimate~\eqref{eq:velocity-free-input} controls $\ehat\vb$ by $C({\qnum(v)})$. During the current bounce the dominant force is parallel to the fixed wall normal. Thus~\eqref{eq:upper-primitive} bounds the additional derivative by $C\|\ehat(C_i I_i(v))\|$ up to discarded errors. The last term of~\eqref{eq:three-functional-second} and ${\qnum(v)}=o((2+v)^{p-1})$ by~\eqref{eq:position-count} give $\|\ehat\vb(v)\|=o_L(1)(2+v)^{p-1}$. Integrating on the decreasing balls with nonincreasing radius gives $\|\ehat\va(v)\|=o_L(1)(2+v)^p$. These estimates improve the first line of~\eqref{eq:velocity-shifts}. The higher shifts, the admission of new orders with the old cutoff and finite continuation follow as in Step~{\bf 4} of~\autoref{prop:three-weak-transfer}.
\end{proof}

\paragraph{Summation using the incoming normal speeds.}
In the first test of~\eqref{eq:three-functional-tests} an increment at one wall is multiplied by the sum of the later wall integrals. The decrease of a single timelike component of the velocity bounds this latter sum, even for an arbitrarily long alternation.

\begin{lemma}[Summation of the wall integrals after a given entrance]\label{lem:three-speed-tail}
Assume the radial, normal velocity and free derivative estimates of~\autoref{subsec:three-quadratic}, with the logarithmic count of~\autoref{cor:logarithmic-bounce-count} and $e^{\hstop(t)}\lesssim\ell_{\log}(t)={\log t}$. Before imposing the tests of~\autoref{prop:three-functional-growth}, put $\mathfrak b_i=-G(\barrew,\vb(l_i,x_*))$ with $\barrew=\sum_A w^A$, and $U_i=\|u_i\|_{L^\infty(\Mcal_{l_i})}$. For every observed prefix one has
\bse
\bel{eq:three-causal-tail}
 \sum_{j\leq i,\ l_i\leq t}\|f_i\|\lesssim \ell_j\mathfrak b_j
 \qquad(l_j\leq t),
\ee
\bel{eq:three-causal-first}
 \sum_{l_i\leq t}\|f_i\|M_\perp(l_i)
 \leq o_L(1)+C\sum_{r_j\leq t}
       \ell_j^2\mathfrak b_j U_j\|\Pi\mathcal D_j\log|C_j|\|.
\ee
\ese
In particular the first test follows if $\ell_j^2\mathfrak b_j^2\|\Pi\mathcal D_j\log|C_j|\|\leq g(\log(1/\mathfrak b_j))$ at completed reflections, for a fixed nonnegative nonincreasing integrable function $g$ on $[0,\infty)$.
\end{lemma}
\phantomsection\label{rates:use:18138}

\begin{proof}
\noindent{\bf 1.} \emph{The decrease of the velocity.}
By~\autoref{lem:edge-basis} the vector $\barrew$ is future timelike in dimension $3$. Hence $\mathfrak b_i\asymp\vbtot(l_i,x_*)$. The inequalities $1\lesssim Y\leq2\vatot\vbtot$, $\vatot\lesssim2+t$ and the ridge estimate~\eqref{eq:geometric-ridge-bounds} with $\vatot\gtrsim\sqrt{\widetilde t_i}$ and $Y\asymp1$ imply
\be
 \widetilde t_i^{-1}\lesssim\mathfrak b_i\lesssim
 \widetilde t_i^{-1/2}\ell_i^\beta,\qquad
 \ell_i\asymp 1+\log(1/\mathfrak b_i).
\ee
For consecutive entrances the reflection and free flight estimates in~\autoref{lem:three-longitudinal} give $\mathfrak b_{i+1}=\mathfrak b_i+u_i(x_*)$ up to a rapidly decreasing error. The spatial oscillation of $u_i$ is rapidly decreasing as well. By~\eqref{eq:three-log-speed}, $\mathfrak b_i-\mathfrak b_{i+1}\geq U_i/2$ for large $L$. At the last entrance $m$ we use only $U_m\lesssim\mathfrak b_m$. The positive orders of $u_i$ cost $\Obig(z(l_i)\widetilde t_i^p)=o(U_i)$, so $\|f_i\|\lesssim\ell_i U_i$. For $w(x)=1+\log(1/x)$, monotonicity gives
\be
 \sum_{j\leq i<m}\ell_i U_i
 \lesssim\int_{\mathfrak b_m}^{\mathfrak b_j}w(x)\,dx,\qquad
 \ell_m U_m\lesssim\int_0^{\mathfrak b_m}w(x)\,dx .
\ee
Adding proves~\eqref{eq:three-causal-tail} without a future exit.

\vskip.2cm
\noindent{\bf 2.} \emph{Reversing the two finite sums.}
The quotient rule and $\|\ehat u_j\|\lesssim1$ give
\bel{eq:three-weighted-projected}
 M_\perp(t)\lesssim {\qnum(t)}\ell_{\log}(t)
  +\sum_{r_j\leq t}\bigl\|(u_j/C_j)\Pi\mathcal D_j\log|C_j|\bigr\| .
\ee
The first two terms contribute $o_L(1)$ after multiplication at each entrance by $\|f_i\|$ and summation, by~\autoref{cor:logarithmic-bounce-count}. Each remaining increment contributes at most $C\ell_j U_j\|\Pi\mathcal D_j\log|C_j|\|$ times the tail in~\eqref{eq:three-causal-tail}. This proves~\eqref{eq:three-causal-first}.

\vskip.2cm
\noindent{\bf 3.} \emph{A sufficient growth bound.}
Write $y_j=\log(1/\mathfrak b_j)$. For $j<m$ one has $U_j/\mathfrak b_j\lesssim\min(1,y_{j+1}-y_j)$. In each interval $[k,k+1)$ the sum of these truncated increments is at most two, counting the last crossing separately. The possible last term $U_m/\mathfrak b_m$ is bounded as well. Hence the sum on the right of~\eqref{eq:three-causal-first} is bounded by $C\sum_{k\geq\lfloor y_1\rfloor}g(k)=o_L(1)$ since $\mathfrak b_1\lesssim L^{-1}$ by squeezing. An empty list requires no estimate.
\end{proof}

\paragraph{The first derivative of the incoming coefficient.}
For nonlinear continuation we can dispense with the differentiated sum~\eqref{eq:impulse-gradient-sum}. Indeed, in the energy estimate each shear or torsion component occurs with its own exponential weight. Only the coefficient of the current wall can lose this decay. Its evolution during the bounce has a rapidly decreasing right-hand side.

\begin{proposition}[Nonlinear continuation from first derivatives at entrance in dimension $3$]\label{prop:three-first-only}
Use the data, geometric margins and provisional estimates of~\autoref{subsec:three-quadratic} for logarithmic ridge thickness, with the growth allowed in~\autoref{prop:three-functional-growth}. In~\eqref{eq:velocity-shifts} use the reduced first derivative estimate of~\autoref{prop:velocity-input}. Suppose $\Xi_{\vS}(v)\lesssim(2+v)^\alpha$ with $\alpha\geq1$ fixed before the choice of radius. Take $p>\max(4,2\alpha+1)$ and then $D_0$ sufficiently large. At an entrance let $K_i=\Kmax(l_i)$ and set
\bse
\bel{eq:three-entry-log-first}
 \Lambda_{i,1}=\|\ehat\log|C_i|\|_{G^\infty_{s,z(l_i)|K_i-2}(\Mcal_{l_i})},
 \qquad H_{\rm prof}(v)=\sqrt{2+v}+
       \sum_{l_i\leq v}\frac{\Lambda_{i,1}}{\sqrt{\widetilde t_i}} .
\ee
The nonlinear Gevrey bounds with amplitude $\Xi_{\vS}$ for the growing components and the continuation conclusion of~\autoref{prop:three-weak-transfer} follow if, uniformly on the provisional intervals,
\bel{eq:three-profile-budgets}
 \sum_{l_i\leq t}\|f_i\| M_\perp(l_i)=o_L(1),\qquad
 \sup_{t_0\leq v\leq t}\frac{\ell_{\log}(v) H_{\rm prof}(v)}{\Xi_{\vS}(v)}=o_L(1).
\ee
\ese
These tests include the last entrance, even if the exit has not been reached.
\end{proposition}
\phantomsection\label{rates:use:18189}

\begin{proof}
\noindent{\bf 1.} \emph{The active coefficient and the energy.}
We work up to the first loss of a provisional bound. At free times all shear and torsion weights decay. Hence~\eqref{eq:velocity-full-tail} is available at entry before imposing any first derivative estimate on the new active coefficient. By~\eqref{eq:three-profile-budgets}, $\Lambda_{i,1}\lesssim\widetilde t_i^{\alpha+1/2}$. The positive orders of $\log|C_i|$ through $K_i-1$ cost at most $z(l_i)\Lambda_{i,1}=o_L(1)$. Expanding the exponential at the point value and using the wall margin gives
\be
 \|C_i^{-1}\|\lesssim\ell_i,\qquad
 \|\ehat C_i\|\lesssim 1+\Xi_{\vS}(l_i)\Lambda_{i,1}
 \lesssim\widetilde t_i^{2\alpha+1/2}.
\ee
Indeed the product rule first gives the derivative through $K_i-2$. Its remaining orders are exponentially small by~\eqref{eq:velocity-full-tail} with $\nu=1$. Splitting off one derivative now gives a small positive seminorm of $C_i$ at all orders, justifying the full inverse estimate. The same tail bound gives $\|\ehat\log|C_i|\|\lesssim 1+\Lambda_{i,1}$.

For the energy and the velocity during the passage we need only~\eqref{eq:active-finite-orders}. Indeed, with $M,m$ fixed as in~\autoref{cor:active-finite-orders}, separating one derivative bounds that sum by $C_m z(l_i)\widetilde t_i^{2\alpha+1/2}$, which is $O(\widetilde t_i^{-M})$ for the prescribed choice of $D_0$. The cutoff comparison~\eqref{eq:three-frozen-cutoff-range} gives $2+l_i\lesssim K_i^2$. We use~\autoref{cor:active-finite-orders} at this point. For the unweighted derivative in the wall integral we still propagate the bound $(2+v)^p$ through $K_i-2$. The equation for the active coefficient in~\eqref{Sdom} or~\eqref{Tdom} contains only discarded terms, so its derivative differs from the entrance derivative by a rapidly decreasing error. Here the fixed extra shifts in the errors may use $p'$ in~\eqref{eq:velocity-shifts}. The entrance estimate therefore propagates through the observation, with the old cutoff at an exit.

\vskip.2cm
\noindent{\bf 2.} \emph{The wall integral.}
By~\eqref{eq:velocity-free-input} and the incoming speed estimate, $\|\ehat u_i\|\lesssim1$ and $\|u_i\|\lesssim\widetilde t_i^{-1/2}$. The quotient rule and~\autoref{cor:logarithmic-bounce-count} give
\bse
\be
 \sum_{l_i\leq v}\|\ehat f_i\|
 \lesssim\sum_{l_i\leq v}\ell_i(1+\widetilde t_i^{-1/2}\Lambda_{i,1})
 \lesssim\ell_{\log}(v)H_{\rm prof}(v).
\ee
At $z_i=w_{A_i}\cdot\va(l_i)$, the displacement formula of~\autoref{prop:joined},~\eqref{eq:wall-pair-transport} and~\eqref{eq:three-log-speed} give
\be
 \frac{\|\ehat z_i\|}{\sqrt{\widetilde t_i}}
 \lesssim \sqrt{\widetilde t_i}+
 \sum_{j<i}\bigl(\ell_j^{3\beta/2}+\widetilde t_j^{-1/2}\Lambda_{j,1}\bigr)
 \lesssim H_{\rm prof}(l_i).
\ee
\ese
For the current passage use~\eqref{eq:three-stop-identity}. The term with $\ehat z_i$ costs at most $C\ell_i H_{\rm prof}(l_i)$. For the duration use $(v-l_i)u_i=\log|C_i|-\log(-u_i)-z_i-\psi_i(v)$ and the bound on $\psi_i\lambda_i(1-\lambda_i)$ on the phase strip. This costs $C\ell_i(\ell_i+\hsub(l_i))$. Thus, including the current integral and the summable errors, we have
\be
 \sum_{l_i\leq v}\|\ehat I_i(v_i)\|\lesssim\ell_{\log}(v)H_{\rm prof}(v).
\ee

\vskip.2cm
\noindent{\bf 3.} \emph{Closing the reduced estimates.}
Sum~\eqref{eq:upper-transfer} in the full Gevrey norm at the observation. The algebraic multipliers have product bounded by $\exp(C\sum_i\|f_i\|)$, which is bounded by~\eqref{eq:three-causal-tail}. The frozen fields have bounded norms by the provisional frame estimates. This gives
\be
 \|(\vS,\vT)(v)\|+\|\ehat(P,P^{-1})(v)\|
 \lesssim 1+\ell_{\log}(v)H_{\rm prof}(v).
\ee
For the two frame derivatives we used the algebraic transfers of the frame and its inverse, which contain no spatial derivative of $I_i$ before differentiation. For the components required to stay bounded at order zero, Step~{\bf 1} of~\autoref{prop:three-functional-growth} applies in $L^\infty$ alone, by the first test in~\eqref{eq:three-profile-budgets}. For the other components the second test improves the amplitude.

At free times we have~\eqref{eq:velocity-free-input}. On the current passage differentiate $C_iI_i=-u_i\lambda_i$ up to the rapidly decreasing error. Using Step~{\bf 2} in~\eqref{eq:observed-fraction} bounds $\|\ehat\vb(v)\|$ by $C({\qnum(v)}+H_{\rm prof}(v))$. Integrating on the decreasing balls gives $\|\ehat\va(v)\|\lesssim (2+v)^{1+\alpha}$. Thus the first line of~\eqref{eq:velocity-shifts} holds for all required components. The higher shifts follow by the factorial ratio within the cutoff and~\eqref{eq:velocity-full-tail} beyond it. We conclude as in Step~{\bf 4} of~\autoref{prop:three-weak-transfer}. No second derivative of an incoming logarithm was estimated separately.
\end{proof}

\paragraph{A sufficient estimate on the incoming first derivatives.}
For the amplitude $\Xi_{\vS}=\deltab\hder$ of~\eqref{std-rolling-high}, both tests in~\eqref{eq:three-profile-budgets} follow from the single estimate
\bse
\bel{eq:three-weighted-first-only}
 \sum_{l_i\leq t}\ell_i^2\mathfrak b_i U_i\,\Lambda_{i,1}=o_L(1)
\ee
uniformly up to the observation. For logarithmic ridge thickness the normal velocities can be summed on each dyadic interval before estimating the incoming derivatives. Use the sets $\mathcal J_D$ of~\autoref{prop:three-block-entrances} up to time $t$, retaining the passages specified in~\autoref{prop:three-functional-growth}. Then
\bel{eq:three-entrance-dyadic}
 \sum_{l_i\leq t}\ell_i^2\mathfrak b_i U_i\,\Lambda_{i,1}
 \lesssim \sum_{D:\,\mathcal J_D\ne\varnothing}
 \frac{({\log D})^{2+\beta}}{D}
 \max_{i\in\mathcal J_D}\Lambda_{i,1}.
\ee
Indeed, let $i_D$ be the first retained entrance in the interval. Step~{\bf 1} of~\autoref{lem:three-speed-tail} gives $\sum_{i\in\mathcal J_D}U_i\lesssim\mathfrak b_{i_D}$ by telescoping, using only $U_m\lesssim\mathfrak b_m$ at the last entrance $m$. On this interval $\vatot\lesssim\sqrt D({\log D})^{\beta/2}$ by the ridge bound. Since $\rho^2\asymp D$ and $\rho^2\vbtot\lesssim Y\vatot$ with $Y\lesssim1$, we obtain $\mathfrak b_i\lesssim D^{-1/2}({\log D})^{\beta/2}$. This proves~\eqref{eq:three-entrance-dyadic} without a factor counting the entrances. In particular $\Lambda_{i,1}\lesssim\widetilde t_i/\ell_i^{3+\beta+\eta}$ for any fixed $\eta>0$ suffices for~\eqref{eq:three-weighted-first-only}, since the dyadic sum is $\Obig(({\log L})^{-\eta})$ for $t_0\asymp L^2$.

We record a consequence for $W=\vS_1{}^3$ that will be used at walls $2$ and $3$. At the central point, with $W_i=W(l_i,x_*)$, we have
\bel{eq:three-weighted-W}
 \sum_{l_i\leq t}\ell_i U_i |W_i|
 \leq o_L(1)+C\sum_{r_j\leq t}\ell_j^2\mathfrak b_j U_j
 \|\Pi\mathcal D_j\log|C_j|\|_{L^\infty(\Mcal_{l_j})}.
\ee
Indeed $|W_i|\lesssim M_\perp(l_i)$ by~\eqref{eq:three-transfer-projection}. Insert~\eqref{eq:three-weighted-projected} at the left trace. The terms ${\qnum(l_i)}\ell_i$ contribute $o_L(1)$ by the preceding dyadic bound on $\sum U_i$ and~\autoref{cor:logarithmic-bounce-count}. Each earlier completed increment is multiplied by at most $\sum_{i>j}\ell_i U_i\lesssim\ell_j\mathfrak b_j$ by Step~{\bf 1} of~\autoref{lem:three-speed-tail}. This proves~\eqref{eq:three-weighted-W}. The projected derivative on its right does not involve $\ve_3\log|C_j|$.
\ese
We now deduce~\eqref{eq:three-profile-budgets} from~\eqref{eq:three-weighted-first-only}. The bounded frame coefficients give
$\|\Pi\mathcal D_i\log|C_i|\|_{L^\infty}\lesssim\Lambda_{i,1}$, so~\eqref{eq:three-causal-first} gives the first test. For the second, $\mathfrak b_i\gtrsim U_i$ and~\eqref{eq:three-log-speed} give
\be
 \frac{1}{\ell_i^2\mathfrak b_i U_i\sqrt{\widetilde t_i}}
 \lesssim \sqrt{\widetilde t_i}\,\ell_i^{3\beta-2}.
\ee
Consequently $\ell_{\log}(v)H_{\rm prof}(v)\lesssim\sqrt{2+v}\,\ell_{\log}(v)(1+\ell_{\log}(v)^{\max(3\beta-2,0)})$. This is $o_L(\Xi_{\vS}(v))$ since $\hder(v)\gtrsim(2+v)^{2/3}$ and $v\geq t_0\asymp L^2$. The last summand uses only entrance data. In particular Step~{\bf 3} of~\autoref{lem:three-speed-tail} applies if $\ell_i^2\mathfrak b_i^2\Lambda_{i,1}$ has a common nonincreasing integrable majorant in $\log(1/\mathfrak b_i)$. This sufficient estimate uses the full first derivative even where only its projection is needed. For the logarithmic thickness one sufficient bound on the numerator alone is
\bel{eq:three-entry-numerator}
 \|\ehat C_i\|_{G^\infty_{s,z(l_i)|K_i-2}(\Mcal_{l_i})}\lesssim \hder(l_i),
\ee
where here $\hder$ is computed with the logarithmic thickness in~\eqref{eq:inverse-radius-factor}. Indeed $\hder(l_i)\lesssim\widetilde t_i^{5/6}(1+\ell_i^{1+\beta/2})$ by~\eqref{eq:common-switching} and~\autoref{cor:logarithmic-bounce-count}. The positive orders of $C_i$ through $K_i-1$ cost at most $z(l_i)$ times the left-hand side. By the radius bound of~\autoref{prop:three-first-only} this is $o_L(1/\ell_i)$, so geometric expansion at each point gives $\Lambda_{i,1}\lesssim\ell_i\hder(l_i)$. Since $\mathfrak b_i\lesssim \widetilde t_i^{-1/2}\ell_i^\beta$, the required majorant is a polynomial times an exponentially decreasing function of $\log(1/\mathfrak b_i)$. The verification of~\eqref{eq:three-profile-budgets} for arbitrary histories and the estimate~\eqref{eq:three-weak-var} for the first variation remain separate.
\phantomsection\label{rates:use:18273}
\par

\begin{proposition}[First derivatives entering the bounds for $\vS_2{}^3$ and $\vT^1{}_{13}$]\label{prop:three-pairs}
In the setting of~\autoref{prop:three-first-only}, take $\Xi_{\vS}=\deltab\hder$ with logarithmic thickness. For $l_i\leq v$ write $v_i$ for the last time observed on passage $i$ and put
\bel{eq:three-pair-inner}
 \Sigma_{A,i}^{\,d}=\sum_{\substack{j<i\\ A_j=A}} f_j\,\ve_d(l_j)\log|C_j| .
\ee
Only completed reflections enter this sum. On the provisional interval, uniformly on $\Mcal_v$, one has
\bse
\bel{eq:three-pair-shear}
 \vS_2{}^3(v)-\vS_2{}^3(t_0)
 =-\sum_{\substack{l_i\leq v\\A_i=2}} I_i(v_i) \Sigma_{1,i}^{\,2}+o_L(1),
\ee
\bel{eq:three-pair-torsion}
 \vT^1{}_{13}(v)-\vT^1{}_{13}(t_0)
 =\sum_{\substack{l_i\leq v\\A_i=2}} I_i(v_i) \Sigma_{3,i}^{\,1}
 -\sum_{\substack{l_i\leq v\\A_i=3}} I_i(v_i) \Sigma_{2,i}^{\,1}+o_L(1).
\ee
\ese
All other components in the last two lines of~\eqref{std-rolling-zero} change by $o_L(1)$. In~\autoref{prop:three-first-only} one may therefore replace the first test of~\eqref{eq:three-profile-budgets} by smallness, uniformly in $v$, of the right-hand sides of~\eqref{eq:three-pair-shear} and~\eqref{eq:three-pair-torsion}.
\end{proposition}
\phantomsection\label{rates:use:18297}

\begin{proof}
\noindent{\bf 1.} \emph{The algebraic changes.}
Write $F_i=F(l_i)$ as in~\eqref{eq:upper-transfer} and let $\Pi_0$ keep the components in the last two lines of~\eqref{std-rolling-zero}. Since $\Pi_0\mathcal D_i=0$, expansion to first order in the wall integral gives
\bse
\be
 \Pi_0(F(v)-F(t_0))=\sum_{l_i\leq v} I_i(v_i)\Pi_0 L_i F_i+o_L(1).
\ee
Indeed $|I_i(v_i)|\lesssim\ell_i U_i$ up to rapidly decreasing errors, also on the last passage. The quadratic remainder costs at most $C\sum_i\ell_i^2\mathfrak b_i^2(1+\Xi_{\vS}(l_i))=o_L(1)$ by~\autoref{cor:logarithmic-bounce-count}. In the linear term we can replace $F_i$, up to a total error $o_L(1)$, by $\sum_{j<i}\mathcal D_j f_j$. In fact~\eqref{eq:upper-transfer} at the earlier exits gives
\be
 \Bigl\| F_i-\sum_{j<i}\mathcal D_j f_j\Bigr\|_\infty
 \lesssim 1+\sum_{j<i}\ell_j U_j(1+\Xi_{\vS}(l_j)).
\ee
\ese
Multiplication by $\ell_i U_i$ and summation cost $o_L(1)$ by the tail estimate $\sum_{i\geq j}\ell_i U_i\lesssim\ell_j\mathfrak b_j$ proved in~\autoref{lem:three-speed-tail}. This argument uses only the provisional amplitude at entry.

\vskip.2cm
\noindent{\bf 2.} \emph{The nonzero components.}
For a scalar $g$, the only nonzero entries of $\Pi_0L_i\mathcal D_j g$ are
\be
\begin{aligned}
 (\Pi_0 L_i\mathcal D_j g)_{2}{}^3 &=\ve_2(l_j)g &&\quad (A_j,A_i)=(1,2),\\
 (\Pi_0 L_i\mathcal D_j g)^1{}_{13} &=-\ve_1(l_j)g &&\quad (A_j,A_i)=(3,2),\\
 (\Pi_0 L_i\mathcal D_j g)^1{}_{13} &=\ve_1(l_j)g &&\quad (A_j,A_i)=(2,3).
\end{aligned}
\ee
Indeed wall $1$ acts algebraically only on the first row of the shear in dimension $3$. Wall $2$ sends $\vS_1{}^3$ to $\vS_2{}^3$ and contributes $-\vT^2{}_{13}$ to $\vT^1{}_{13}$. Wall $3$ contributes $\vT^1{}_{12}$ to $\vT^1{}_{13}$. The other outputs from the list in~\eqref{eq:spatial-impulse-operator} are deleted by $\Pi_0$. Now $\ve_d f_j=-C_j^{-1}\ve_d u_j-f_j\ve_d\log|C_j|$ at $l_j$. The first term costs $C\ell_j$ and its total contribution is at most $C\sum_j\ell_j^2\mathfrak b_j=o_L(1)$. This gives the two identities. In Step~{\bf 3} of~\autoref{prop:three-first-only} they give the required estimates on the bounded components. The other steps there use only the second test.
\end{proof}

\begin{lemma}[Weighted changes of velocity on the observed passages]\label{lem:weighted-velocity-changes}
In the setting of~\autoref{subsec:three-quadratic} with logarithmic thickness, let $v_i$ be the last time observed on passage $i$ and $\Delta_i\vb=\vb(v_i)-\vb(l_i)$. For every fixed $p\geq0$, $1<s<2$ and $D\geq 2+t_0$ one has
\bel{eq:velocity-change-tail}
 \sum_{\widetilde t_i\geq D,\ l_i\leq v}
 \widetilde t_i^{\delta_s}e^{p\hstop(l_i)}
 |\Delta_i\vb(x_*)|
 \lesssim_{s,p} D^{-(1/s-1/2)}({\log D})^{\beta/2+p}.
\ee
The same bound holds for the sum with $\|\Delta_i\vb\|_{L^\infty(\Mcal_{v_i})}$ and for the sum with $U_i=\sup_{\Mcal_{l_i}}|u_i|$ over reflected passages and a possible last unfinished passage. The constants are independent of the observation time.
\end{lemma}
For other rates, the dyadic terms to sum are $D^{\delta_s}e^{p\hstop(2D)}\sup_{D\leq2+t\leq2D}\vbtot(t,x_*)$. The bound $\vbtot\lesssim D^{-\delta_s}$ alone gives no strict gain. Under the same velocity and error estimates, $\hstop(D)=o(\log D)$ allows any decay exponent strictly below $1/s-1/2$ for each fixed $p$. This comparison does not verify the other rolling conditions.

At a free entrance the positive orders of $u_i$ through $K-1$ cost at most $C R_{\vb}(l_i)\|\ehat u_i\|_{G^\infty_{s,R_{\vb}(l_i)|K-2}}$. In particular the estimate for $U_i$ also holds for the truncated norm of $u_i$ at the radius $z(l_i)$ of~\autoref{prop:velocity-input} by~\eqref{eq:velocity-free-input} and the logarithmic count. This last assertion uses the provisional derivative bounds in~\autoref{cor:smaller-cutoff-energy}.

\begin{proof}
\noindent{\bf 1.} \emph{The velocity on one line.}
On $D\leq2+t\leq2D$, the ridge inequality gives $\vatot\lesssim\sqrt D({\log D})^{\beta/2}$. Since $Y\geq\rho^2\vbtot/(2\vatot)$, $Y\lesssim1$ and $\rho^2\asymp D$, we obtain
\bse
\bel{eq:velocity-change-block}
 \vbtot\lesssim D^{-1/2}({\log D})^{\beta/2},\qquad
 \int_{D\leq2+t\leq2D}|\del_t\vb(t,x_*)|\,dt
 \lesssim D^{-1/2}({\log D})^{\beta/2}.
\ee
Indeed the velocity equation gives $|\del_t\vb|\lesssim\Ucal_{\dom}$ by~\eqref{eq:relative-wall-remainders}. Integrate~\eqref{bound-NGVb-corr} for a fixed $V\in\Chamberred(w)$ on the observed part of the interval. Positivity bounds the integral by the speed at the first endpoint. Split each passage at the dyadic boundaries. On every piece the weight at entry is at most the current weight, and the interiors of the pieces are disjoint. Thus the sum is bounded by
\be
 C\sum_{k\geq0}(2^kD)^{\delta_s-1/2}
 (1+\log(2^kD))^{\beta/2+p}.
\ee
\ese
Since $\delta_s-1/2=-(1/s-1/2)<0$, this proves~\eqref{eq:velocity-change-tail}. The bound need not be uniform as $s$ tends to $2$.

\vskip.2cm
\noindent{\bf 2.} \emph{The suprema and the last entrance.}
By~\eqref{equa-KDJ39} the oscillations at both ends cost $O_N(\widetilde t_i^{-N})$ for each fixed $N$. Their weighted sum satisfies the same estimate by~\autoref{cor:logarithmic-bounce-count}. At a completed reflection, $w_{A_i}\cdot\Delta_i\vb=-2u_i$ up to the rapidly decreasing reflection error. For the last passage use $U_i\lesssim\vbtot(l_i,x_*)$ up to the oscillation error and apply the first estimate in~\eqref{eq:velocity-change-block} directly. No comparison of an incoming speed with an unobserved change of velocity is involved.
\end{proof}

\subsection{Velocity scale on the reached intervals}
\label{subsec:three-radius-shear}

\paragraph{Integration of the scalar coefficient.}
We return to the loss of one derivative in the transfer of $S$ and $T$. We first estimate the term in which all the differentiations fall on the logarithm. In this calculation we can divide by a radius tending to zero. The choice of its rate of decrease is important.

We fix $V\in\Chamberred(w)$ with $V_{\rm tot}=1$ and work on the reference line. We write
\be\label{eq:three-radius-pairing}
 b_V(t)\coloneqq G(-V,\vb(t,x_*)),\qquad
 b_V\asymp\vbtot,\qquad -\del_t b_V\asymp\Ucal_{\dom}(t,x_*).
\ee
The last comparison follows from the differential squeezing estimate~\eqref{bound-NGVb-corr}. We take the logarithmic thickness, $1<s<2$ and the cutoff~\eqref{eq:smaller-frozen-order}. We keep the old order through the left trace at an exit. For late times we have
\be\label{eq:three-radius-speed}
 (2+t)^{-1/2}\ell_{\log}(t)^{-\beta/2}
 \lesssim b_V(t)\lesssim (2+t)^{-1/2}\ell_{\log}(t)^{\beta/2}.
\ee
Indeed the upper bound follows from~\eqref{eq:velocity-change-block}. For the lower bound we use $1\lesssim Y\lesssim\vatot b_V$ and the upper bound on $\vatot$ in the proof of~\autoref{lem:weighted-velocity-changes}.

\section{Comparison with dominant reflections in dimension \texorpdfstring{$n=3$}{n = 3}}
\label{sec:three-returns}

\subsection{Comparison with the dominant transfers}

We retain the comparison at fixed times while the geometric and incoming derivative bounds of~\autoref{prop:energy-through-restorations} hold and the estimates of the time scales of the reached alternations. They are used for the probabilistic continuation argument in Part~\ref{part:4}.

{\begin{corollary}[Comparison at fixed times with the dominant transfers]\label{cor:three-actual-string}
Let $n=3$. Consider a sequence of $m$ reached entrances at comparable time scales $2+l_i\asymp D$, with complete intervening passages at walls $1,2,3$ and the same provisional bounds and active margins as in~\autoref{subsec:three-quadratic}. Let $q$ be the order of the comparison at the last entrance. Use the fixed-time derivatives, including the reserved shifts through order $q+m+4\lesssim D^{2\delta}$, below the old cutoff. Assume the rapidly decreasing free and single-wall errors of~\autoref{prop:impulse-gradient}, the lower speed bound $-u_i\gtrsim D^{-5/6}$, and the exponential weight $e^{-cD^{1/6}}$ through these orders, with $2\delta<1/6$. The exact comparison uses the velocity reflection and~\eqref{eq:upper-transfer} without remainders, with $I_i=-u_i/C_i$ at completed reflections. With coincident data at the first entrance the discrepancy, through order $q$ at the last entrance in the norms of Step~2 below and in the unweighted derivative lists, is $O(e^{-c'D^{1/6}})$ for some $c'>0$. For the corresponding variation with initial norm $\varepsilon$ using~\eqref{eq:three-variation-reached-sum} after normalization, it is $O_L(\varepsilon e^{-c'D^{1/6}})$. No use is made of the exit of the last passage.
\end{corollary}
\phantomsection\label{rates:use:18391}
\begin{proof}
\noindent{\bf 1.} \emph{The dominant updates.}
On each completed passage use the velocity reflection and the shear, torsion and frame updates of~\eqref{eq:upper-transfer} with its leading wall integral. The free intervals in this comparison leave the velocity and the wall coefficients fixed. At wall $3$ the symmetry generator has the same triangular grading as at wall $2$ by Step~{\bf 1} of~\autoref{prop:diag-common-propagation}. Its exponential is a polynomial of bounded degree. The frame direction in the differentiated source is unchanged under the dominant update, by~\eqref{Edom}. Thus each update uses at most one extra derivative, also at wall $3$.

\vskip.2cm
\noindent{\bf 2.} \emph{Comparison before forming the fraction.}
We compare the physical transfers, so no estimate of an inverse polynomial in the auxiliary parameter is needed. Use the time scale $D$ and the order $q$ of the statement. For $h\leq q+m+4$ take at $x_*$
\be
 |f|_h=\sum_{k=0}^h\frac{D^{-Pk}}{k!}\sum_{|I|=k}|\ehat_I f(x_*)| .
\ee
By the cutoff assumption these orders are available before each transfer. Choose $P$ after the polynomial inverse bounds of~\autoref{cor:both-diagonal}. Increasing $P$ if needed gives polynomial bounds and positive sums $o(D^{-4})$ also after multiplication by the largest polynomial inverse bound for the reference fields by the bootstrap bounds at $z$. This leaves a strict margin for division by a speed of size at least $cD^{-5/6}$. The inverse of the active wall coefficient has a polynomial bound by expansion about its value at $x_*$. The norm is submultiplicative and differentiation from $h$ to $h-1$ costs at most $hD^P$.

On each complete passage and the adjoining free flight the error in the dominant transfer obtained from~\eqref{eq:upper-transfer} by taking $I_i=-u_i/C_i$ is bounded by $C\exp(-cD^{1/6})$ in these norms with the required fixed shifts. Indeed the discarded terms in~\eqref{eq:upper-transfer} keep their exponential weight, and the difference of the incoming and outgoing speeds has inverse bounded by $C D^{5/6}$ in the division of the difference of squares. By~\eqref{eq:position-coarse-variation} and the varied transfer in~\autoref{subsec:three-continuation}, the same error after variation costs at most $C_L\varepsilon\exp(-cD^{1/6}+C_LD^\delta\log D)$. For clarity, for $h\le q+m+4$ the cost of passing from the norm at $z_1$ to the derivative list is at most

The factor from the Gevrey weights at order $k\leq h$ after conversion to this norm is bounded by
\be
 ( \sqrt{3}\,D^{-P}/z )^k(k!)^{s-1}
 \leq \bigl(C D^{D_0+2\delta(s-1)-P}\bigr)^k .
\ee
Here $\sqrt{3}^{\,k}$ accounts for summation over ordered words. Thus a single increase of $P$ absorbs any fixed polynomial prefactor in the positive orders. For the variation one uses the same calculation with the exponent of $z_1$ and retains the full bound~\eqref{eq:three-variation-reached-sum}. No constant depending on $k$ is iterated.
\be
 \max_{0\le j\le h}(j!)^s z_1^{-j}\le \exp(C h\log D).
\ee
Indeed $z_1^{-1}$ is polynomial in the time scale and $h\log D=o(D^{1/6})$. The logarithm of the normalized sum in~\eqref{eq:three-variation-reached-sum} is $O(D^\delta\log D)$ by the coarse count, also negligible on this scale. The fixed-order constants in~\eqref{eq:three-uniform-variation} are never summed.

\vskip.2cm
\noindent{\bf 3.} \emph{Iteration of the errors.}
Start with zero discrepancy and decrease the available comparison order by one per transfer. Fix $p_*$ such that the scalar inverses cost at most $D^{p_*}$. As long as the discrepancy in the fields is at most $D^{-p_*-3}$, subtraction of two transfers costs a factor $D^C$ by the polynomial bounds and the identity for the difference of two inverses. Thus the accumulated discrepancy is bounded by $\exp(-c D^{1/6}+Cm\log D)$, which improves this provisional bound. On varying the data the same factor acts on the discrepancy of the variation; the additional term is bounded by $D^C$ times the discrepancy of the fields times the size of the actual variation. The cost of the variation, $C_L\varepsilon\exp(C_LD^{\delta}\log D)$, and of removing the weights, at most $\exp(C(q+m+1)\log D)$, are absorbed by the same strict exponent inequality. This proves the claimed bounds.
\end{proof}

}
\subsection{Time scales and orders on the reached alternations}
\begin{proposition}[Time scales and retained orders]\label{prop:three-moving-orders}
Take the logarithmic ridge thickness with $\beta>2$ and the normal speed and radial bounds of~\autoref{subsec:three-quadratic}, while the geometric and incoming derivative bounds of~\autoref{prop:energy-through-restorations} hold. Use the single-wall reflection law with rapidly decreasing errors on each reached passage. Consider a list from entrance $i$ to a last observed entrance $m$, with $D=2+l_m$, $\ell=\log D$. Suppose it consists of $b+1$ alternations of walls $1,2$ with at most a fixed number of intervening reflections per alternation. On a string starting at entrance $p$ set $v=(2+l_p)^{-1/2}$. Then one has
\bel{eq:three-string-time}
 \frac{D}{2+l_i}\lesssim \ell^{C(b+1)},\qquad
 D^{-1/2}\leq v\lesssim D^{-1/2}\ell^{C(b+1)}.
\ee
In particular the ratios for one alternation are bounded by powers of $\ell$. If $b=O(\log\ell)$ the factors $\ell^{C(b+1)}$ are $D^{o(1)}$.

For an alternation of length $m$ numbered locally from $1$ to $m$, with maximum available order $Q$ at its last entrance, we use
\bel{eq:three-moving-orders}
 \rho=D^{-\alpha},\qquad
 r=\min\Bigl(Q,\Bigl\lceil C_0 m\frac{\log\ell}{\log D}\Bigr\rceil\Bigr),
 \qquad 4<\alpha<D_0 .
\ee
Here $D_0$ is the exponent of the smaller reference radius. In comparing tensors at successive interior entrances, restriction to the transverse directions is made subject to the condition
\bel{eq:three-minors-radius}
 (z_h/z_{h+1})^{d-1}\leq D^{1/4}.
\ee
This last inequality is a test of the radius ratio. It is to be checked for the orders $d$ used in the stopped argument. At the final entrance the full tensor is retained.
\end{proposition}
\phantomsection\label{rates:use:18441}
\begin{proof}
At the first entrance of an alternation put $d_0=(\vb^1+\vb^2)(l_p,x_*)$. The constraint and the radial upper bound give $|u_p|^2\lesssim d_0\,\vbtot(l_p,x_*)$ up to rapidly decreasing errors. By the lower normal speed in~\eqref{eq:three-log-speed}, we deduce $d_0\gtrsim (2+l_p)^{-1/2}\ell^{-7\beta/2}$, as in Step~{\bf 2} of~\autoref{lem:three-speed-sums}. Both the reflections preserve this sum. The accumulated errors are negligible relative to $d_0$, by the logarithmic count and rapid decay starting at $l_p$. At any reached entrance $h$ in the alternation the radial upper bound gives $d_0\lesssim (2+l_h)^{-1/2}\ell^{\beta/2}$. Consequently $(2+l_h)/(2+l_p)\lesssim\ell^{8\beta}$.

At each of the intervening reflections, the future timelike linear functional $-G(\barrew,\vb)$ before and after the reflection is comparable, with fixed constants, by the Lorentz reflection and the finite set of walls. The two radial bounds in~\eqref{eq:three-radius-speed} therefore bound the ratio of successive entrance time scales by a power of $\ell$, allowing the rapid errors on the intervening free interval. Multiplying along the $b+1$ strings gives~\eqref{eq:three-string-time}. The proof uses no exit following the last entrance.
\end{proof}

The radius restriction~\eqref{eq:three-minors-radius} can be checked directly from the actual entrance times. For $z_h=(2+l_h)^{-D_0}$ it is equivalent to
\be
 D_0(d-1)\log\bigl((2+l_{h+1})/(2+l_h)\bigr)\leq\tfrac14\log D .
\ee
On a single alternation~\eqref{eq:three-string-time} therefore suffices uniformly for $d-1=o(\log D/\log\ell)$. For larger orders the time comparison alone gives no such conclusion. Neither this restriction nor a gain of radius across a complete reflection is used for continuation under~\eqref{eq:observed-speed-profile}.

\subsection{Proof of the continuation and stability theorems in dimension \texorpdfstring{$n=3$}{n = 3}}\label{sec:variation-bruno}

We prove the assertions of Theorems~\ref{thm:rolling-existence-conditional} and~\ref{thm:rolling-linear-stability} for the prepared family in dimension $3$. Fix a finite observation time. We work in the initial reference throughout, including when a diagonal change is used to restore the lower bounds on the wall coefficients.

\begin{proof}
\noindent{\bf 1.} \emph{The entrance bounds.}
Start with the local solution of~\autoref{sec:rolling-existence}. The logarithmic count of~\autoref{cor:logarithmic-bounce-count} is finite on each bounded interval. Before the first entrance the sums in~\eqref{eq:observed-speed-profile} are empty. At each subsequent entrance $l_i$, Step~{\bf 3} of~\autoref{prop:energy-through-restorations} supplies the energy and the high orders on the free trace. The active derivative bounds used in that step concern only earlier passages. The wall margin at the preceding free cut supplies the polynomial inverse bound at $l_i$.

If~\eqref{eq:observed-speed-profile} holds through $l_i$, its diagonal summand starts the estimate of the active derivative by Step~{\bf 4} of that proposition. The position estimate~\eqref{eq:observed-speed-phase} uses only earlier displacements. On the current passage apply~\eqref{eq:three-stop-identity} at the observation time. For a restored coefficient use the estimate for $\theta_i/|C_i(x_*)|$ in~\autoref{lem:restoration-turn-cost} and its extension to the symmetry walls in~\autoref{cor:both-diagonal}. In particular the estimate before the turn does not use a lower bound obtained at the turn. This gives the differentiated integral through the last observed portion. If the entrance bound is exceeded, only the free trace from the left has been used.

\noindent{\bf 2.} \emph{Pointwise bounds and energy.}
Under the original wall alternative, the argument of~\autoref{prop:continuation-observed-speeds} applies with the provisional estimates supplied and improved in~\autoref{prop:energy-through-restorations}. No simultaneous lower bound on three coefficients is needed in this case. With restorations and $k,g\geq1$ one obtains~\eqref{eq:restoration-shear-only}. For arbitrary positive factors use~\eqref{eq:both-diagonal-frame}--\eqref{eq:both-diagonal-amplitudes}. The stronger conclusion under the prescribed choices of $g$ and the bound on $\Lambda_j^+$ follows from~\eqref{eq:restoration-backward-rates} and~\eqref{eq:frame-recovery-tail}. It is not used in proving continuation.

In each case the energy is estimated in the original reference. Its traces agree at a restoration, and the old cutoff supplies all newly admitted orders at an exit. Thus~\eqref{std-rolling-en} holds uniformly in $N$ on the interval under consideration.

\noindent{\bf 3.} \emph{A finite endpoint.}
Let $t_{\rm f}<\infty$ be an endpoint with the prescribed domain margins. On $[t_0,t_{\rm f})$ the amplitudes, the count and $a_*$ are bounded. In particular
\be
 \inf_{t_0\leq t<t_{\rm f}}R_2(t)\geq c_2(2+t_{\rm f})^{-D_0}>0,\qquad
 \sup_{N\geq0}\sup_{t_0\leq t<t_{\rm f}}
 \mathcal E_{s,R_2(t)|N}(t;U)<\infty .
\ee
Apply~\autoref{prop:restart-finite} at any fixed integer order $m>3/2+3$ and~\autoref{cor:positive-restart-radius} at all orders. The former gives~\eqref{eq:finite-geometric-test} by Sobolev embedding and reconstruction, and the latter gives a positive Gevrey radius including the inverse frame. The geometric extension in~\autoref{prop:two-restart} does not imply persistence of the rolling inequalities beyond $t_{\rm f}$.

\noindent{\bf 4.} \emph{First variation.}
Keep the changes of reference fixed under variation. Apply~\autoref{prop:three-uniform-variation} on the interval obtained above. For normalized initial data, extraction of order $k$ from~\eqref{eq:three-variation-reached-sum} costs at most $(k!)^s z_1(t)^{-k}$. Its logarithm is $O_k(\log t)$ since $z_1$ is an inverse power of $2+t$ times a fixed constant. By~\autoref{cor:logarithmic-bounce-count},
\be
 (1+\qnum(t)+\log t)\log t\lesssim(\log t)^{2+\beta/2}.
\ee
This proves~\eqref{eq:three-fixed-order-statement}, with constants independent of $L$ and of the endpoint. Homogeneity gives the result for arbitrary initial norm. For increasing orders one retains~\eqref{eq:three-variation-reached-sum} itself.
\end{proof}

\part{Gevrey-probabilistic genericity of pointed rolling developments}
\label{part:3}
We compare the solid and cosmological billiards near ridges and cusps and study the persistence of the dominant wall coefficients in Sections~\ref{sec:solid}--\ref{sec:wall-persistence-higher}. In Sections~\ref{sec:initial-vacuum}--\ref{sec:ridge-probability} we construct vacuum data, project a Gaussian law onto the constraints and estimate the probability of first contacts. Section~\ref{sec:observer-selection} treats timelike observers for $4\leq n\leq9$. Section~\ref{sec:high-dimensions} treats the final Kasner epoch for $n\geq10$. \autoref{part:4} addresses the selection of observers in dimension $3$.

\section{The solid billiard and comparison with the cosmological billiard}
\label{sec:solid}

\subsection{Unfolding solid billiard trajectories}

\paragraph{Reflection matrices.}
We first replace the smooth interactions with the dominant walls by instantaneous Lorentzian reflections. Unfolding makes the position affine in billiard time and gives a hyperbolic geodesic after radial normalization. We compute the variations, count the reflections in terms of their separation from the other walls and compare the solid and Einstein evolutions along a prescribed finite sequence of walls. Finally, for $4\leq n\leq9$, we compare the normalized Einstein trajectory with a geodesic on each radial interval, with the accuracy needed near ridges in~\autoref{sec:ridge-probability} below.

We write $u\cdot v=G(u,v)$ and identify wall covectors with their Lorentzian dual vectors using $G$. Thus $(w_A\otimes w_A)u=(w_A\cdot u)w_A$ and $w_A\cdot w_A=G^{-1}(w_A,w_A)=2$ for the vacuum walls in dimension $n\geq3$. The reflection formula holds for any normalization of the wall. Indeed the asymptotic velocities of the single-wall solution satisfy
\be
\vb_{+ \infty} = \vb_{- \infty} - \frac{2}{w_A\cdot w_A} (w_A\cdot\vb_{- \infty}) w_A.
\ee

\begin{definition}
For each wall $w_A$, the \niceword{wall reflection} associated with~$w_A$ is
\be
R_A\coloneqq\Id- \frac{2}{w_A\cdot w_A}w_A\otimes w_A, \qquad
R_A u \coloneqq u - \frac{2 \,w_A\cdot u}{w_A\cdot w_A} w_A .
\ee
\end{definition}

\paragraph{Solid billiard model.}

At a fixed spatial point the dominant billiard freezes the shear and torsion coefficients $C_A$ in $\Ucal_{\dom}=\sum_A C_A^2e^{-2w_A\cdot\va}$. Near one wall we keep its exponential alone and match the smooth profile to the incoming data. The solid billiard replaces this profile by an instantaneous reflection between affine Kasner trajectories. Freezing the coefficients affects the wall forces, while suppressing the duration of a bounce affects the observation times. We estimate these errors separately.

\begin{definition}
A \niceword{solid billiard trajectory} with wall collection $(w_A)_{A\in\Acal}$ is a map $t \mapsto(\va,\vb)$ with continuous position $\va\in\overline{\Chamber(w)}$ and nonzero velocity, satisfying the following conditions.
\bei

\item On each open Kasner epoch one has $\del_t\va=\vb$, $\del_t\vb=0$ and $\va\in\Chamber(w)$. The velocity admits one-sided limits at the impacts.

\item At an impact with wall $A$ one has $w_A\cdot\va=0$, $w_B\cdot\va>0$ for $B\neq A$ and $w_A\cdot\vb^-<0$. The incoming and outgoing velocities satisfy $\vb^+=R_A\vb^-$. At the impact itself one uses the right trace unless otherwise specified.

\item The Hamiltonian constraint $\vb\cdot\vb=0$ is satisfied and $\vb$ is future-oriented at all times.
\eei
One requires that the bounces be locally finite and allows a final Kasner epoch of infinite duration.
\end{definition}

We measure the change in the velocity by pairing it with a fixed future timelike vector in the chamber.

\begin{lemma}[Preservation of the constraint and dissipation in the solid billiard]
If the initial velocity of the solid billiard is nonzero and future null, it remains nonzero and future null. For $V \in \IntCone \cap \Chamber(w)$, at a given bounce where $\vb^+=R_A\vb^-$, one has the \niceword{dissipation inequality}
\bel{Vbp-Vbm-01}
  0 < \frac{V\cdot\vb^+}{V\cdot\vb^-} < 1 .
\ee
\end{lemma}

\begin{proof}
\bse
The reflection $R_A$ is an involutive Lorentzian isometry, as is checked by expanding $(R_Au)\cdot(R_Av)$. It fixes the projection of $V$ onto $w_A^\perp$, which is future timelike since $w_A$ is spacelike and thus preserves the future null cone. Since $V\cdot\vb^\pm<0$, the lower bound in~\eqref{Vbp-Vbm-01} follows. At a bounce, we obtain
\bel{spacelike-difference-vb}
\vb^+ - \vb^- =R_A\vb^- - \vb^- =- \frac{2w_A\cdot\vb^-}{w_A\cdot w_A} w_A.
\ee
This difference is spacelike by transversality. Contracting with $V$, we deduce from $w_A\cdot\vb^-<0<w_A\cdot V$ that
\be
V\cdot\vb^+ - V\cdot\vb^- = \frac{2(-w_A\cdot\vb^-)(V\cdot w_A)}{w_A\cdot w_A} > 0,
\ee
which proves strict decrease of $-G(V,\vb)$ and hence~\eqref{Vbp-Vbm-01}.
\ese
\end{proof}

\paragraph{Coxeter group and unfolding.}

Starting at $\sigma_0$ in the interior, we denote the impact times by $\sigma_j$ and the walls encountered by $A_j$ for $j\geq1$. We set $U_0=\Id$ and $U_q=R_{A_q}\cdots R_{A_1}$, with the last reflection on the left. On the epoch after $q$ impacts we obtain
\be
 U_q^{-1} \va(t)= \va(\sigma_0)+(t- \sigma_0)\vb(\sigma_0), \qquad U_q^{-1} \vb(t)= \vb(\sigma_0),
 \qquad \sigma_q<t<\sigma_{q+1}.
\ee
The position formula holds at both endpoints. In the velocity formula we use $\vb(\sigma_q^+)$ and $\vb(\sigma_{q+1}^-)$ at the respective finite endpoints. Indeed $w_{A_q}\cdot\va(\sigma_q)=0$, so $R_{A_q}$ fixes the point and the two unfolded segments have matching velocities. This also covers a final infinite epoch. For the global construction we consider the future unit hyperboloid and its closed chamber
\be
 \Hbb^{n-1} \coloneqq\{u \in \IntCone \mid u\cdot u=-1\}, \qquad
 \overline{\Chamber(w)} \cap\Hbb^{n-1}.
\ee
By~\autoref{prop:part-cone}, choose an arbitrary direction $V\in\IntCone\cap\Chamber(w)$. Recall that the Gram matrix of the cosmological billiard (computed in~\autoref{subsec:proof-chamber-future}) has diagonal entries $2$ and off-diagonal entries $0,-1,-2$. The orthogonal projection $V-(w_A\cdot V)w_A/2$ is future timelike and has strictly positive scalar products with the other walls. After normalization it lies in the relative interior of the face $A$.
\bei

\item If $w_A\cdot w_B=0$ or $-1$, the common orthogonal projection is likewise future timelike and lies strictly on the positive side of all other walls. The inverse of the positive definite $2 \times2$ Gram matrix has nonnegative entries, so the vector subtracted from $V$ is a positive linear combination of $w_A,w_B$. These faces thus meet at a ridge, with dihedral angle $\pi/m_{AB}$ given by $\cos(\pi/m_{AB})=-w_A\cdot w_B/2$.

\item If $w_A\cdot w_B=-2$, the vector $w_A+w_B$ is nonzero and null. No timelike vector is orthogonal to both normals, and the two hyperplanes are asymptotic.
\eei
These properties allow us to apply the reflection theorem for hyperbolic Coxeter polyhedra~\cite{Ratcliffe2019}. Irrespective of its volume, the closed chamber on the future unit hyperboloid is a fundamental domain for the discrete group $W(w)$ generated by the reflections. Its Coxeter presentation has relations
\be
 R_A^2= \Id, \quad (R_AR_B)^{m_{AB}}= \Id\ (m_{AB}<\infty), \quad
 m_{AB}= \begin{cases}2,&w_A\cdot w_B=0,\\3,&w_A\cdot w_B=-1,\\\infty,&w_A\cdot w_B=-2,\end{cases} \quad A\neq B.
\ee

For $n=3$ we have $m_{12}=\infty$, $m_{13}=2$ and $m_{23}=3$. For $n\geq4$ the pairs of consecutive symmetry walls and the pairs $(1,2),(1,n-1)$ have $m_{AB}=3$. All other distinct pairs have $m_{AB}=2$. The chamber has finite hyperbolic volume for $3\leq n\leq9$ and infinite volume for $n\geq10$~\cite{Damour-Henneaux-Nicolai}. Its translates cover $\Hbb^{n-1}$ with disjoint interiors (cf.~\autoref{prop:chamber-future}).

\paragraph{Hyperboloidal billiard and geodesics.}

We now project the solid trajectory onto the hyperboloid and compute its arclength in terms of the conserved positive pairing $-G(\va,\vb)$.

\begin{proposition}[Hyperbolic geodesics and their parametrization]\label{prop:solid-hyperbolic-geodesics}
For a solution of the solid billiard with initial position in $\IntCone\cap\Chamber(w)$ and initial velocity nonzero and future null, the normalized position
\be
\va^{\text{unit}}=\va/\rho, \qquad \rho=(-G(\va,\va))^{1/2},
\ee
traces a \emph{piecewise geodesic} on the unit hyperboloid, reflecting at $w_A\cdot\va^{\text{unit}}=0$. The scalar $- \va\cdot\vb$ is \emph{constant}, equal to $D\coloneqq- \va(\sigma_0)\cdot\vb(\sigma_0)>0$, and the hyperbolic arclength $s$ along the trajectory satisfies
\bel{equa-at-most-quadr}
 \rho^2(t)= \rho^2(\sigma_0)+2D(t- \sigma_0), \qquad s(t)-s(\sigma_0)= \log\frac{\rho(t)}{\rho(\sigma_0)}.
\ee
Conversely, the future null affine trajectory with the same initial data determines a global solid billiard trajectory by folding, provided its hyperbolic projection \emph{avoids intersections} of distinct reflection hyperplanes.
\end{proposition}

\begin{proof}
The position remains future timelike, since on each Kasner epoch a future null vector multiplied by a nonnegative time increment is added to a future timelike vector. The plane spanned by the entrance position and the velocity has signature $(-,+)$. Its intersection with the future unit hyperboloid is a geodesic. Each reflection fixes the impact point and induces the corresponding hyperbolic reflection. Along a Kasner epoch, $\del_t(\va\cdot\vb)=0$, while at a bounce $\va\cdot R_A\vb^-= \va\cdot\vb^-$. Hence $- \va\cdot\vb=D$. Differentiating $\rho^2=-G(\va,\va)$ yields $\del_t\rho=D/\rho$, while the identity~\eqref{eq:rolling-hyperbolic-speed} gives
\be
 G(\del_t\va^{\text{unit}},\del_t\va^{\text{unit}})=\frac{(\del_t\rho)^2}{\rho^2}=\frac{D^2}{\rho^4}.
\ee
Integrating gives the two formulas, with equality in the hyperbolic length bound~\eqref{eq:rolling-hyperbolic-length}. Conversely, the future null affine ray stays future timelike from its initial point onwards. Its radial projection is therefore a geodesic defined for all $t\geq\sigma_0$. For any fixed reference point at hyperbolic distance at most $M$ from every point of a compact geodesic segment, reflections in hyperplanes meeting this segment displace that reference point by at most $2M$. By discreteness (and properness of the hyperbolic isometry action), only finitely many such reflections occur. Tangency to a totally geodesic hyperplane would force the entire geodesic to lie in it. Thus a geodesic starting in the interior and avoiding intersections crosses each hyperplane transversally at most once. Folding with the trace convention above gives a solution with locally finitely many bounces. This construction excludes multiple collisions.
\end{proof}

\subsection{Linearization of the solid billiard}
\label{subsec:linearized-solid-billiard}

\paragraph{Linearized solid billiard.}

We now vary the initial data on a compact time interval whose endpoints lie inside Kasner epochs and whose bounces are transversal and against individual walls. By transversality and strict separation from the other walls at these finitely many impacts, sufficiently small variations preserve the sequence of walls, but \emph{not the impact times}. Variations are taken at fixed billiard time $t$, with one-sided limits at impacts.

\begin{definition}
 Given a solution $t\mapsto(\va,\vb)$ of the solid billiard, a \niceword{linearized solution} is $t\mapsto(\va',\vb')$ such that
\bei
\item $\del_t\va' = \vb'$ and $\del_t\vb' =0$ in every Kasner epoch,
\item at each bounce against the wall $A$, $\va'^+=R_A\va'^-$ and $\vb'^+=R_A\vb'^-$,
\item the linearized constraint $G(\vb,\vb')=0$ holds.
\eei
\end{definition}

\begin{proposition}[Exact linearized trajectories of the solid billiard]\label{prop:solid-linearized-exact}
Consider a solid billiard trajectory with initial data at $\sigma_0$. On the Kasner epoch following the $q$-th bounce, any linearized trajectory satisfies
\bel{equa-solid-lin}
 U_q^{-1} \va'(t)= \va'(\sigma_0)+(t- \sigma_0)\vb'(\sigma_0), \qquad U_q^{-1} \vb'(t)= \vb'(\sigma_0).
\ee
In particular, one preserves the linearized constraint and the Lorentzian squared norm of $\vb'$. Consider in addition a differentiable family of initial data satisfying the null constraint, on a compact time interval whose endpoints are inside Kasner epochs and whose impacts are simple and transverse. Then the variation at fixed billiard time solves this linearized system on the open epochs with the indicated traces, and the impact times vary according to
\be
 \sigma'_q=- \frac{w_{A_q} \cdot\va'(\sigma_q^-)}{w_{A_q} \cdot\vb(\sigma_q^-)}.
\ee
\end{proposition}

For future timelike initial position and future null velocity, the unfolded hyperbolic geodesic, in terms of its arclength $s$ measured from $\sigma_0$, is
\be
 e^{-s} \frac{\va(\sigma_0)}{\rho(\sigma_0)}+ \sinh s\,\frac{\rho(\sigma_0)\vb(\sigma_0)}{D}.
\ee
At fixed $s$ the variations are Jacobi fields along the unfolded geodesic. We reflect them on each open Kasner epoch. The folding map need not be differentiable at a face, so we use lateral traces there.

\begin{proof}
The unfolded variations solve the affine system and have matching one-sided limits at all impacts, hence giving the formula \eqref{equa-solid-lin}. Both scalar products are preserved by $U_q$. For actual variations of initial data, differentiation of $w_{A_q} \cdot\va(\sigma_q)=0$ on the incoming branch gives the impact-time formula by transversality. Differentiating the continuity relation $\va^-=\va^+$ at the moving impact time gives us
\be
 \va'^+- \va'^-=(\vb^- - \vb^+)\sigma'_q=(R_{A_q}- \Id)\va'^-.
\ee
Since the incoming and outgoing velocities are constant on their respective Kasner epochs, differentiation of the velocity reflection yields $\vb'^+=R_{A_q} \vb'^-$. Thus even though the position is continuous, its variation at fixed time is reflected as well.
\end{proof}

\paragraph{Growth of the linearized velocity.}

The Lorentzian squared norm of $\vb'$ is conserved, but the component parallel to the null velocity may grow. We bound this component as follows.

\begin{proposition}[Projection of the linearized velocity]\label{prop:solid-linearized-projection}
Consider a linearized solution about a solid billiard trajectory with nonzero future null velocity. Fix $V\in\IntCone\cap\Chamber(w)$.
\bei
\item One has the decomposition
\be
  \vb' =u' + \frac{G(V,\vb')}{G(V,\vb)} \vb,
\ee
where $u'\in V^\perp$ and $G(u',u')=G(\vb',\vb')\geq0$ is independent of time.
\vskip.2cm
\item Denote the positive pairings after successive reflections by
 \be
d_0=-G(V,\vb(\sigma_0)), \qquad d_q=-G(V,\vb(\sigma_q^+))
\ee
for $q\geq1$. Then $0<d_q<d_{q-1}$. On an open epoch let $q=N(t)$ be the number of preceding impacts. One has
\be
 |G(V,\vb'(t))|\leq \frac{d_q}{d_0}|G(V,\vb'(\sigma_0))| +C_V \,G(u',u')^{1/2} \sum_{j =1}^q\frac{d_q}{d_j},
\ee
where $C_V$ depends only on the walls and the vector $V$. In particular, $|\vb'(t)|\lesssim_V (1+N(t))|\vb'(\sigma_0)|$ for the whole sequence.
\eei
\end{proposition}

\begin{proof}
\bse
By the definition of $u'$ and the constraints $G(\vb,\vb)=G(\vb,\vb')=0$, we have
\be
 G(V,u')=0, \qquad G(u',u')=G(\vb',\vb').
\ee
The latter is preserved by all reflections, so $u'$ stays on a fixed $(n-2)$-sphere in $V^\perp$ (or is zero). On the other hand, at a reflection $R_A= \Id- \frac{2}{w_A\cdot w_A}w_A\otimes w_A$, the component $G(V,\vb')$ transforms as
\be
 G(V,R_A\vb') =G(V,\vb') - \frac{2(w_A\cdot V)(w_A\cdot\vb')}{w_A\cdot w_A} =- \frac{2(w_A\cdot V)(w_A\cdot u')}{w_A\cdot w_A}+ \frac{G(V,R_A\vb)}{G(V,\vb)}G(V,\vb').
\ee
The first term is bounded in absolute value by $C G(u',u')^{1/2}$, since $V^\perp$ is spacelike. By the dissipation inequality~\eqref{Vbp-Vbm-01}, the second coefficient is $d_j/d_{j-1} \in(0,1)$ at the $j$-th bounce. Iterating this inequality gives the weighted sum in the proposition. Finally, $|u'|\lesssim_V G(u',u')^{1/2}$, $G(u',u')^{1/2} \lesssim_n|\vb'(\sigma_0)|$, and $|\vb|\lesssim_V d_q$. Using $d_q/d_j\leq1$ gives the bound on $\vb'$.
\ese
\end{proof}

\subsection{Counting reflections and the formula for forced variations}

\paragraph{Bounce frequency bounds.}

By~\eqref{equa-at-most-quadr} the hyperbolic length is exactly $\log(\rho(t)/\rho(\sigma_0))$. This alone gives no uniform bound on the number of reflections, since consecutive impacts can be close near a ridge. We measure the separation from the other reflecting hyperplanes at each impact.

\begin{proposition}[Number of reflections and growth of the linearized trajectory]\label{prop:solid-bounce-count}
Under the assumptions of~\autoref{prop:solid-hyperbolic-geodesics}, let $\delta:[\rho(\sigma_0),\infty)\to(0,\infty)$ be nonincreasing. Suppose that at every impact $\sigma_j$ the hyperbolic distance from $\va^{\text{unit}}(\sigma_j)$ to each other wall hyperplane is at least $\delta(\rho(\sigma_j))$.
Fix $V\in\IntCone\cap\Chamber(w)$. Then, for any linearized solution along this trajectory and any time $t$ in a Kasner epoch, with $N(t)$ the number of preceding bounces, one has
\be
\aligned
 N(t)&\leq 1+ \int_{\rho(\sigma_0)}^{\rho(t)}\frac{dR}{R\delta(R)},
 \qquad\quad
 |\vb'(t)| \lesssim_V\Big(1+ \int_{\rho(\sigma_0)}^{\rho(t)}\frac{dR}{R\delta(R)}\Big)|\vb'(\sigma_0)|.
\endaligned
\ee
\end{proposition}

For constant separation $\delta>0$ the count simplifies to
\be
 N(t)\leq 1+\delta^{-1}\log\bigl(\rho(t)/\rho(\sigma_0)\bigr).
\ee
This gives logarithmic growth in billiard time. If $\delta(R)\geq cR^{-\beta}$ with $c,\beta>0$, both bounds grow at most like $1+\rho(t)^\beta$, with constants depending on $c,\beta$. This separation function is local to the solid model. We count the entrances of the smooth evolution separately in~\autoref{thm:cusp-closure}.

\begin{proof}
Successive bounces are against \emph{distinct walls}, since an outgoing affine segment cannot hit the same wall again. The length of the hyperbolic segment from $\sigma_j$ to $\sigma_{j+1}$ is therefore at least $\delta(\rho(\sigma_j))$. By the arclength formula in~\autoref{prop:solid-hyperbolic-geodesics} and the monotonicity of $\delta$, we obtain
\be
 \int_{\rho(\sigma_j)}^{\rho(\sigma_{j+1})}\frac{dR}{R\delta(R)}
 \geq\frac{\log(\rho(\sigma_{j+1})/\rho(\sigma_j))}{\delta(\rho(\sigma_j))}\geq1.
\ee
For $N(t)\geq2$ we sum over the $N(t)-1$ completed flights between impacts. The bound is immediate for $N(t)=0,1$. We conclude by~\autoref{prop:solid-linearized-projection}.
\end{proof}

\paragraph{Duhamel formula on a prescribed sequence of bounces.}

On a finite interval we allow integrable sources $f_a,f_b$ in $\del_t\va'=\vb'+f_a$, $\del_t\vb'=f_b$ between impacts. At $\sigma_j$ let $r_{a,j}=\va'^+-R_{A_j}\va'^-$ and $r_{b,j}=\vb'^+-R_{A_j}\vb'^-$ be the position and velocity defects. We take $U(u)=U_j$ on the open epoch after $\sigma_j$. Integrating on each interval and adding the transported jumps, we obtain for $t$ after the first $q$ impacts and before the next one
\be
\aligned
U_q^{-1} \vb'(t) & = \vb'(\sigma_0)+ \int_{\sigma_0}^t U(u)^{-1}f_b(u) \, du+ \sum_{j =1}^q U_j^{-1}r_{b,j},
\\
U_q^{-1} \va'(t) & = \va'(\sigma_0)+(t- \sigma_0)\vb'(\sigma_0)
 + \int_{\sigma_0}^t U(u)^{-1} \big(f_a(u)+(t-u)f_b(u)\big) \, du
 \\
 & \quad + \sum_{j =1}^q U_j^{-1} \big(r_{a,j}+(t- \sigma_j)r_{b,j} \big).
\endaligned
\ee
Indeed $U$ is constant on each flight. Multiplication by $U_j^{-1}$ removes its homogeneous reflection at the initial impact. Integrating the velocity defect from $\sigma_j$ to $t$ gives the factor $t-\sigma_j$. This identity requires neither a bound on $U$ nor preservation of the linearized constraint by the sources.

\subsection{Comparison of positions, velocities, and impact times}
\label{sec:billiard-comparison}

\label{subsec:solid-comparison}

\paragraph{The order of the reflections.}
We first compare two prescribed sequences of encounters, then unfold the Einstein trajectory using only the walls it actually meets.

\paragraph{Comparison at the successive bounces.}

We work along the normal flow line at $x_*$ over a finite sequence of complete bounces. We assume that a solid trajectory meets the same walls in the same order. The comparison below neither constructs such a trajectory nor guarantees that the sequences will continue to agree.

At the smooth exits we write $a_q=\va(t_{2q+2},x_*)$ and $b_q=\vb(t_{2q+2},x_*)$. We compare them with the position $a_q^{\rm sol}$ and outgoing velocity $b_q^{\rm sol}$ at the solid impact time $\sigma_q$. The height at a smooth exit is positive, whereas the solid impact has height zero. The index $0$ denotes initial data at $t_0$ and $\sigma_0$, respectively. For the common wall $A_q$ we define the elapsed times and the local defects by
\be
\aligned
L_q & \coloneqq t_{2q+2}- t_{2q}, \qquad L_q^{\rm sol} \coloneqq\sigma_q- \sigma_{q-1},
\\
r_{a,q} & \coloneqq a_q-a_{q-1}-L_q b_{q-1}, \qquad r_{b,q} \coloneqq b_q-R_{A_q}b_{q-1}.
\endaligned
\ee
Each defect covers one Kasner epoch and the following bounce. We make no smallness assumption on it.

\begin{proposition}[Comparison of the nonlinear trajectories over finitely many bounces]\label{prop--solid-non-compare}
Suppose the rolling trajectory at $x_*$ completes $q$ passages and the solid trajectory has the same successive walls $A_1,\ldots,A_q$. Let $U_0=\Id$ and $U_j=R_{A_j}\cdots R_{A_1}$ for $1\leq j\leq q$.
\bei
\item At the respective exits and impacts one has
\be
\aligned
b_q-b_q^{\rm sol} & =U_q(b_0-b_0^{\rm sol})+ \sum_{j =1}^q U_qU_j^{-1}r_{b,j},
\\
|a_q-a_q^{\rm sol}| & \leq |a_0-a_0^{\rm sol}| + \sum_{j =1}^q L_j|b_{j-1}-b_{j-1}^{\rm sol}| + \sum_{j =1}^q \big(|L_j-L_j^{\rm sol}|\,|b_{j-1}^{\rm sol}| +|r_{a,j}|\big).
\endaligned
\ee
\vskip.2cm
\item For $1\leq j\leq q$ with $w_{A_j}\cdot b_{j-1}\ne0$, one has
\be
|L_j-L_j^{\rm sol}|\lesssim_n
\frac{|w_{A_j} \cdot a_j| +|a_{j-1}-a_{j-1}^{\rm sol}| +L_j^{\rm sol}|b_{j-1}-b_{j-1}^{\rm sol}| +|r_{a,j}|}{|w_{A_j} \cdot b_{j-1}|}.
\ee
\eei
\end{proposition}

\begin{proof}
The solid billiard trajectory obeys $b_j^{\rm sol}=R_{A_j}b_{j-1}^{\rm sol}$ and $a_j^{\rm sol}=a_{j-1}^{\rm sol}+L_j^{\rm sol}b_{j-1}^{\rm sol}$. Subtracting these relations from those defining the errors and multiplying the velocity relation by $U_j^{-1}$ gives the first two conclusions by summation. For the duration estimate, use $w_{A_j}\cdot a_j^{\rm sol}=0$ and the identity
\be
 (L_j-L_j^{\rm sol})w_{A_j}\cdot b_{j-1}=
 \begin{aligned}[t]
 &w_{A_j}\cdot a_j-w_{A_j}\cdot(a_{j-1}-a_{j-1}^{\rm sol})\\
 &-L_j^{\rm sol}w_{A_j}\cdot(b_{j-1}-b_{j-1}^{\rm sol})-w_{A_j}\cdot r_{a,j}.
 \end{aligned}
\ee
Taking absolute values and dividing by $|w_{A_j}\cdot b_{j-1}|$ gives the desired bound.
\end{proof}
\paragraph{Unfolding the actual sequence of reflections.}
For a solid trajectory the unfolding in~\autoref{sec:solid} makes the velocity constant and the position affine. Each reflection fixes the point of impact. The sequence of eras determines $U_q$ only if it specifies all the reflections up to the observation time. For $n=3$, $k$ pairs beginning at wall $1$ give $(R_2R_1)^k$ and the reverse order gives its inverse. Since $R_2R_1$ has infinite order, we need the first wall and the length of each alternation, including its observed final portion, as well as the intervening visits to wall $3$. The durations, logarithmic shifts and errors affect the displacement, even when the product is known.

For the Einstein trajectory alone we now use its own ordered sequence. On a direct passage without a turn we replace $R_{A_j}$ by $\Id$ both in $U_j$ and in the defects. Since a reflection need not fix a smooth exit, we use the full displacement
\bse
\bel{eq:exit-unfolded-defect}
 \widetilde r_{a,j}=a_j-R_{A_j}(a_{j-1}+L_j b_{j-1})
 =R_{A_j}r_{a,j}+(\Id-R_{A_j})a_j .
\ee
Multiplying the two recurrences by $U_j^{-1}$ gives the increments $U_j^{-1}r_{b,j}$ for the unfolded velocity and $L_jU_{j-1}^{-1}b_{j-1}+U_j^{-1}\widetilde r_{a,j}$ for the unfolded position. Summing first in velocity and then in position gives
\bel{eq:exit-unfolded-sum}
 U_q^{-1}a_q=a_0+(t_{2q+2}-t_0)b_0+
  \sum_{j=1}^q U_j^{-1}\bigl(\widetilde r_{a,j}+(t_{2q+2}-t_{2j+2})r_{b,j}\bigr).
\ee
\ese
On a subsequent free interval we use $U_q^{-1}\va(t,x_*)$ on the left of~\eqref{eq:exit-unfolded-sum}, replace $t_{2q+2}$ by $t$ in both time differences and add $\int_{t_{2q+2}}^t(t-s)U_q^{-1}\del_s\vb(s,x_*)\,ds$ on the right. This formula counts completed passages at their exits. For a comparison during a passage we change the product at the observed turn, as in~\eqref{eq:unfolded-incoming} below.

Under the hypotheses of~\autoref{prop:linear-local-trajectories} and~\autoref{prop:single-wall-endpoints}, with strictly incoming and outgoing velocities, we combine both terms in~\eqref{eq:exit-unfolded-defect} before estimating them. The displacement formula at the actual entrance leaves the shift $\log(|C_A|/\mu)w_A$ evaluated there, the errors in that formula and the reflected integral of $(t_{2j+2}-s)\del_s\vb$ over the preceding Kasner epoch. On an infinite sequence, absolute summability of $U_j^{-1}r_{b,j}$ suffices for convergence of the unfolded velocities. The identity alone gives no uniform Euclidean bound on the transported errors.

\paragraph{Bounds on the errors.}

At $x_*$, under the assumptions of~\autoref{prop:far-wall}, integration of $\del_t\va= \vb$ over the bounce and the estimates during the preceding Kasner epoch give
\be
\aligned
 |r_{b,j}|&\lesssim_n\int_{t_{2j}}^{t_{2j+1}}\Phi_2(t) \,dt+|\vb(t_{2j+2})-R_{A_j}\vb(t_{2j+1})|,\\
 |r_{a,j}|&\lesssim_n\int_{t_{2j}}^{t_{2j+1}}(t_{2j+1}-t)\Phi_2(t) \,dt+(t_{2j+2}-t_{2j+1})\sup_{[t_{2j+1},t_{2j+2}]}|\vb-b_{j-1}|.
\endaligned
\ee
 Under the assumptions of~\autoref{prop:rolling-wall-coefficient} and~\autoref{prop:rolling-impulse}, for a complete bounce against $A=A_j$, $w_A\cdot a_j=2\hsub(t_{2j+2})/3$. Replacing the leading outgoing velocity in~\eqref{eq:exit-velocity-map} by $R_A\vb(t_{2j+1})$ costs $|w_A|(w_A\cdot\vb(t_{2j+1}))_+$. Thus, with $D_A$ as in~\eqref{eq:accumulated-bounce-defect}, we have
\be
\aligned
 &|\vb(t_{2j+2})-R_A\vb(t_{2j+1})|\\
 &{\lesssim_n}\;D_A+|C_A(t_{2j+1})|{e^{-(w_A\cdot\va)(t_{2j+1})}}+|C_A(t_{2j+2})|e^{-2 \hsub(t_{2j+2})/3}
 + \big(w_A\cdot\vb(t_{2j+1})\big)_+ .
\endaligned
\ee
We keep the actual entrance height if the initial point is below the threshold. In $D_A$ the weight $1+\mu_\diamond e^{\hstop}$ multiplies the remainder $e^{-2\hsub}\Phi_2$. For small $D_A/\mu_\diamond$, \eqref{eq:observed-bounce-duration} controls the duration. We estimate the velocity during the passage by~\autoref{prop:rolling-bounce-comparison}. Initial errors include the error in replacing the initial velocity by a null vector. These finite comparisons do not give uniform bounds for arbitrarily many bounces. For variations of the Einstein flow we use Part~\ref{part:2}, since linearizing the solid billiard alone does not control them.

\paragraph{Entrance and exit times.}

In addition to the comparison at the impact times of the solid billiard, we can compare the times at which the two trajectories reach the same (nonzero) wall heights. This distinguishes the error in the Kasner epoch preceding a bounce from the error in the duration of the bounce itself. Namely, consider the $j$-th complete bounce in the setting of~\autoref{prop--solid-non-compare} and let $A=A_j$. With $\nu=-w_A\cdot b_{j-1}^{\rm sol}>0$, the two affine branches of the solid billiard, extended if necessary, reach the entrance and exit heights of the actual trajectory at the times
\be
 \sigma_{2j+1}^{\rm sol}=\sigma_j-\frac{w_A\cdot\va(t_{2j+1})}{\nu},\qquad
 \sigma_{2j+2}^{\rm sol}=\sigma_j+\frac{w_A\cdot\va(t_{2j+2})}{\nu}.
\ee
At the exit we have $w_A\cdot\va(t_{2j+2})=2\hsub(t_{2j+2})/3$, whereas the first bounce may start below the entrance level $\hsub/3$. These times on the extended lines need not belong to the actual solid flights. To measure the effect of the smooth wall we use the \niceword{hyperbolic bounce parameter} of~\eqref{eq:local-normal-speed-amplitude}
\be
 X(t) := \operatorname{arcsinh} \Bigl(\frac{(w_A\cdot\vb)(t)e^{(w_A\cdot\va)(t)}}{2|C_A(t)|} \Bigr).
\ee

\begin{proposition}[Comparison of the entrance and exit times in the two billiards]\label{prop:solid-return-times}
Assume the hypotheses of~\autoref{prop--solid-non-compare}, those of~\autoref{prop:far-wall} on the preceding free interval and those of~\autoref{prop:rolling-impulse} on the complete passage. Let $\nu=-w_A\cdot b_{j-1}^{\rm sol}>0$ and suppose $D_A/\mu_\diamond$ is sufficiently small. If the preceding interval is empty, one uses the initial values and zero integrals.
\bei
\item At entry one has
\be
\aligned
 &|t_{2j+1}-\sigma_{2j+1}^{\rm sol}|\leq |t_{2j}-\sigma_{j-1}|\\
 & \qquad+ \frac{C_n}{\nu} \Big(
 |a_{j-1}-a_{j-1}^{\rm sol}| +(t_{2j+1}-t_{2j})|b_{j-1}-b_{j-1}^{\rm sol}|
 + \int_{t_{2j}}^{t_{2j+1}}(t_{2j+1}-t)\Phi_2(t) \,dt\Big),
\endaligned
\ee
\vskip.2cm
\item At exit one has
\be
\aligned
 |t_{2j+2}-\sigma_{2j+2}^{\rm sol}|
& \leq |t_{2j+1}-\sigma_{2j+1}^{\rm sol}|+C_n\frac{D_A}{\mu_\diamond}\Big(t_{2j+2}-t_{2j+1}+\mu_\diamond^{-1}\Big)\\
& \quad+\Bigl|\frac{X(t_{2j+2})-X(t_{2j+1})}{\mu_\diamond}
 -\frac{w_A\cdot\va(t_{2j+1})+w_A\cdot\va(t_{2j+2})}{\nu}\Bigr|,
\endaligned
\ee
where the two normal speeds satisfy
\be
 |\mu_\diamond-\nu|\lesssim_n
 |b_{j-1}-b_{j-1}^{\rm sol}| +
 \int_{t_{2j}}^{t_{2j+1}} \Phi_2(t) \,dt
 + |C_A(t_{2j+1})|e^{-w_A\cdot\va(t_{2j+1})}.
\ee
\eei
\end{proposition}

The sign of $X$ distinguishes the two branches. For the exact frozen profile with constant $C_A$, suppose the two crossings straddle the turn, with $v_i=(w_A\cdot\vb)(t_{2j+1})<0$ and $(w_A\cdot\vb)(t_{2j+2})>0$. If $|C_A|e^{-w_A\cdot\va}/\mu_\diamond$ tends to zero at both endpoints, then $|X|=w_A\cdot\va+\log(\mu_\diamond/|C_A|)+o(1)$ there. Thus we obtain
\be
X(t_{2j+2})-X(t_{2j+1})
=w_A\cdot\va(t_{2j+1})+w_A\cdot\va(t_{2j+2})+2 \log(\mu_\diamond/|C_A|)+o(1).
\ee
On the same branch the leading term is instead a signed difference of heights. The estimates above compare switching times along a prescribed sequence of walls. In~\autoref{sec:linearized-return-maps} and~\autoref{sec:successive-wall-encounters} we keep the reference times fixed when differentiating the solution across successive bounces.

\begin{proof}
By~\autoref{prop:far-wall}, the incoming position differs from $a_{j-1}+(t_{2j+1}-t_{2j})b_{j-1}$ by a vector bounded by the weighted integral in the first estimate. On the other hand, we obtain
\be
 w_A\cdot\big(a_{j-1}^{\rm sol}+(\sigma_{2j+1}^{\rm sol}-\sigma_{j-1})b_{j-1}^{\rm sol} \big)=w_A\cdot\va(t_{2j+1}).
\ee
Subtracting and dividing by $\nu$ proves the first bound. At entry, writing $v_i=(w_A\cdot\vb)(t_{2j+1})$, we have $|\mu_\diamond-\nu|\leq |v_i+\nu|+2|C_A(t_{2j+1})|e^{-w_A\cdot\va(t_{2j+1})}$. The free velocity estimate bounds $|v_i+\nu|$ by the initial discrepancy and the preceding integral, irrespective of the entrance sign.

\bse
We use the normal evolution equations in the proof of~\autoref{prop:rolling-impulse}, which give
\be
\mu \, \del_t X
 = \del_t (w_A\cdot\vb)+(w_A\cdot\vb)\del_t (w_A\cdot\va)-(w_A\cdot\vb)\del_t C_A/C_A
 = \mu^2 + w_A\cdot\term^{\neq A}_2-(w_A\cdot\vb)\del_t C_A/C_A.
\ee
Since $|(w_A\cdot\vb)|\leq\mu$, $\mu\geq\mu_\diamond/2$ and $|\mu-\mu_\diamond|\lesssim_n D_A$, we infer from~\eqref{equa-err-fc} applied to the velocity remainder and $\del_t C_A$ that
\be
 \big|\del_t X-\mu_\diamond\big|\lesssim_n D_A+
 \big(\mu_\diamond^{-1}+e^{\hstop(t)} \big)e^{-2\hsub(t)}\Phi_2(t).
\ee
Integration yields
\be
 \Bigl|t_{2j+2}-t_{2j+1}-\frac{X(t_{2j+2})-X(t_{2j+1})}{\mu_\diamond} \Bigr|
 \lesssim_n \frac{D_A}{\mu_\diamond} \Big(t_{2j+2}-t_{2j+1}+ \mu_\diamond^{-1} \Big).
\ee
The second assertion now follows from $\sigma_{2j+2}^{\rm sol}-\sigma_{2j+1}^{\rm sol}=\big(w_A\cdot\va(t_{2j+1})+w_A\cdot\va(t_{2j+2})\big)/\nu$.
\ese
\end{proof}

\subsection{Comparison on radial intervals before first contact}
\label{subsec:unfolded-directions}

\paragraph{The incoming direction during a bounce.}
We no longer prescribe a common sequence of reflections. Along the reference line at $x_*$ we write $z=w_A\cdot\va$, $v=w_A\cdot\vb$, $\mu=(v^2+4C_A^2e^{-2z})^{1/2}$ as in~\eqref{eq:local-normal-speed-amplitude}, and $P_A\vb=\vb-vw_A/2$. Let $U_-$ be the ordered product before the current turn. We use $U=U_-$ until the observed minimum of $z$, then $U=U_+=R_AU_-$. If observation ends before the minimum, we keep $U_-$. While $U^{-1}\va$ can jump at the turn, the corrected velocity has the common value
\bel{eq:unfolded-incoming}
 B_{\rm in}=U_-^{-1}(P_A\vb-\mu w_A/2)=U_+^{-1}(P_A\vb+\mu w_A/2).
\ee
Indeed $R_A$ fixes $P_A\vb$ and reverses $w_A$. With $F=\del_t\vb-2C_A^2e^{-2z}w_A$, we have $\del_t z=v$, $\del_t v=\mu^2-v^2+w_A\cdot F$. Differentiating with $U_-$ fixed gives
\bse
\be
 \mu\del_t\mu=v\,w_A\cdot F+4C_Ae^{-2z}\del_t C_A,\qquad
 |\del_t\mu|\leq |w_A\cdot F|+\mu|\del_t C_A/C_A|,
\ee
\be
 \del_t B_{\rm in}=U_-^{-1}\big(P_A F-(\del_t\mu)w_A/2\big),\qquad
 G(B_{\rm in},B_{\rm in})=G(\vb,\vb)+2C_A^2e^{-2z}.
\ee
\ese
For the frozen profile $B_{\rm in}$ is constant and $z=\log(|C_A|/\mu)+|X|+\log(1+e^{-2|X|})$. Thus a logarithmic displacement remains even for the exact profile. On either branch the velocity correction before unfolding is bounded by $|w_A|\,|C_A|e^{-z}$ since $\mu-|v|\leq2|C_A|e^{-z}$.

For the comparison we need exact agreement with the free velocity near the switching levels. Fix a smooth cutoff $0\leq\chi\leq1$, equal to one on $[0,1/5]$ and zero on $[1/4,\infty)$. We put $B=U^{-1}\vb$ on free intervals. During a bounce we set
\bel{eq:unfolded-cutoff}
 B=U^{-1}\bigl(\vb+\tfrac12\chi(z/\hsub)(\operatorname{sgn}(v)\mu-v)w_A\bigr)\quad(v\ne0),
 \qquad B=B_{\rm in}\quad(v=0).
\ee

\paragraph{A common direction on a radial interval.}
We write $\operatorname{Fold}(q)$ for the unique point of the closed chamber in the reflection orbit of $q$. On each reflected chamber the map is an isometry, and the definitions agree on common faces. Subdivision of a compact geodesic segment in the locally finite tessellation, followed by continuity for segments in faces, proves that folding is $1$-Lipschitz. In particular, $\operatorname{Fold}(U^{-1}\va^{\text{unit}})=\va^{\text{unit}}$.

\begin{proposition}[Comparison with a hyperbolic geodesic on radial intervals]\label{prop:unfolded-cap}
Let $4\leq n\leq9$. Assume the hypotheses of~\autoref{thm:cusp-closure} up to the observation time, with~\eqref{eq:single-ridge-law}--\eqref{eq:common-switching} and the margins~\eqref{eq:rolling-strengthened}. Fix an interior point $P$ of the hyperbolic chamber. Since $Y=-G(\va,\vb)\asymp1$, $d=\rho$ is strictly increasing and $d^2\asymp2+t$. Consider each visited interval $D\leq d<2D$, $D=2^jcL$, $j\geq0$, with fixed $0<c\leq\rho_0/L$. Let $\omega_D$ be the unit direction of the projection of $B$ onto $P^\perp$ at the first radius reached in that interval, using $t_0$ in the initial interval. Up to and including any first contact, even during an interrupted passage, one has
\be
 \operatorname{dist}_{\rm hyp}\big(\va^{\text{unit}}(d),\operatorname{Fold}(P\cosh s+\omega_D\sinh s)\big)\leq C,\qquad
 d=\rho,\quad s=\log(d/L).
\ee
With $\omega_0$ the initial direction of the projection of $\vb(t_0,x_*)$ onto $P^\perp$, one also has, for some $\sigma_*>0$,
\bel{eq:direction-drift}
 |\omega_D-\omega_0|\lesssim e^{-\sigma_* L^{1/3}},\qquad
 |\omega_{2D}-\omega_D|\lesssim e^{-\sigma_* D^{1/3}}
\ee
whenever the corresponding intervals are visited. The constants are independent of $D$, $L$ and the stopping time once the parameters and $P,c$ are fixed.
\end{proposition}

\begin{proof}

\noindent{\bf 1.} \emph{Bounds on the unfolded position and the reflections.}
Write $q=U^{-1}\va^{\text{unit}}$. By~\autoref{cor:uniform-entry} and Step~2 of~\autoref{thm:cusp-closure}, $\mu$ has an inverse polynomial lower bound throughout the observed passage and $|C_A|,|C_A|^{-1}$ are polynomially bounded. At any zero of $v$ we have $0\leq z=\log(2|C_A|/\mu)\lesssim1+\log d$ and $\del_t v=\mu^2+w_A\cdot F>0$ for large $L$. Hence there is at most one turn. Each complete passage has one by the entrance and exit signs. The switch lies where $\chi=1$, so~\eqref{eq:unfolded-incoming} makes $B$ continuous. At entry and exit $\chi=0$.

At the switch $q^+-q^-=-zU_-^{-1}w_A/d$, so $-G(q^-,q^+)=1+z^2/d^2$ and the distance is $2\operatorname{arcsinh}(z/(\sqrt2 d))$. Each interval $R\leq d<2R$ meets a bounded number of dyadic time intervals of scale $R^2$. By~\eqref{eq:position-count} there are $\Obig(R^{2\delta})$ turns, allowing also for one passage already in progress. Thus
\bel{eq:unfolded-jumps}
 \sum_i\operatorname{dist}_{\rm hyp}(q_i^-,q_i^+)\lesssim\sum_{j\geq0}(2^jL)^{2\delta-1}(1+\log(2^jL)).
\ee
The sum is $\Obig(L^{-1+2\delta}(1+\log L))$. Between jumps~\eqref{eq:rolling-hyperbolic-length} and initial compactness give, after adding this sum, $\operatorname{dist}_{\rm hyp}(P,q)\leq\log(d/L)+C$. Thus $|q|\lesssim d/L$. A Lorentz boost $L_p$ taking $P$ to $p$ and its inverse have norm at most $C_P(1+|p|)$. Since $L_{\va^{\text{unit}}}^{-1}UL_q$ fixes $P$, it lies in a compact group. The bound $|\va^{\text{unit}}|\lesssim d^{2\delta}$ from~\eqref{eq:position-growth} now gives polynomial bounds on both $U$ and $U^{-1}$.

\vskip.2cm
\noindent{\bf 2.} \emph{Variation of the direction on one radial interval.}
For the single choice~\eqref{eq:unfolded-cutoff}, including its free value, we claim that on the visited interval
\bel{eq:unfolded-variation}
 \operatorname{Var} B+ \sup |G(B,B)|\lesssim e^{-\sigma_* D^{1/3}} .
\ee
Indeed, Step~2 of~\autoref{thm:cusp-closure}, \eqref{eq:relative-wall-remainders} and~\eqref{equa-err-fc} bound the free force, the inactive potentials, the constraint error and $\del_t C_A$ by $Ce^{-c' D^{1/3}}$ at the current time. Where $\chi=1$, the identities for $B_{\rm in}$ eliminate the active force from the derivative and the active potential from the constraint. For $z\geq\hsub/5$ the lower bound for $\mu$ gives $|v|\geq\mu/2$, and we use
\be
 \operatorname{sgn}(v)\mu-v
 =\operatorname{sgn}(v)\frac{4C_A^2e^{-2z}}{\mu+|v|}.
\ee
This expression and its time derivative are exponentially small. Indeed all denominator losses and the factor $v/\hsub-z\del_t\hsub/\hsub^2$ from the cutoff are at most polynomial. The same constraint bound therefore holds in the transition region. The duration is $\Obig(D^2)$ and the matrix norms and count are polynomial, so decreasing $\sigma_*$ proves~\eqref{eq:unfolded-variation}, also on a partial interval.

Set $\beta=-G(P,B)$. Initially $\beta\asymp L^{-1}$ by causality, compactness and~\eqref{eq:balanced-scales}. The sum of the variations is exponentially small in $L^{1/3}$, so this comparison persists. Since $G(B-\beta P,B-\beta P)=\beta^2+G(B,B)$ on the positive definite space $P^\perp$, normalization costs at most $CL$. Applying~\eqref{eq:unfolded-variation} first on one interval and then summing from the initial radius gives~\eqref{eq:direction-drift} and $B=\beta(P+\omega_D)+\Obig(e^{-\sigma_* D^{1/3}})$ on that interval, after one more decrease of $\sigma_*$.

\vskip.2cm
\noindent{\bf 3.} \emph{Distance to the comparison geodesic.}
On free portions $G(q,B)=-Y/d$. On a bounce $|G(q,B)+Y/d|\leq z(|v|+\mu)/(2d)$, where $z\lesssim d^{1/3}$ by the switching threshold and $\mu\lesssim d^{-1+2\delta}$ by causality and the constraint. Thus $|G(q,B)|\lesssim1/d$. By Step~{\bf 2} we get $0<-G(q,P+\omega_D)\lesssim L/d$, while $-G(q,P-\omega_D)\lesssim d/L$ by Step~{\bf 1}. For $s=\log(d/L)$ the identity
\bel{eq:unfolded-distance}
 \cosh\operatorname{dist}_{\rm hyp}(q,P\cosh s+\omega_D\sinh s)
 =-\tfrac12 e^sG(q,P+\omega_D)-\tfrac12 e^{-s}G(q,P-\omega_D)
\ee
gives a uniform bound by Step~{\bf 1}. Folding proves the assertion.
\end{proof}

\paragraph{Accuracy at the scale of a ridge.}
A bounded distance does not resolve a shrinking neighborhood of a ridge. We control the displacement transverse to the geodesic plane and the change in one null component. The second estimate allows us to choose a single origin of arclength for the entire radial interval.

\begin{proposition}[Comparison at the scale of a ridge neighborhood]\label{prop:phase-comparison}
Under the hypotheses of~\autoref{prop:unfolded-cap}, suppose $|\va(t_0,x_*)-\rho_0 P|\leq C$ in the fixed component norm. For the same directions $\omega_D$ one has on each shell reached by the solution
\be
 \operatorname{dist}_{\rm hyp}\bigl(\va^{\text{unit}}(d),\operatorname{Fold}(P\cosh s+\omega_D\sinh s)\bigr)
 \lesssim {D^{-1+2\delta}(1+\log D)},\qquad s=\log(d/L)+\tau_D,\qquad |\tau_D|\lesssim1 .
\ee
The phase $\tau_D$ is determined at the first visited radius in the interval and stays fixed even if the last passage is interrupted.
\end{proposition}
\begin{proof}
\noindent{\bf 1.} \emph{Transverse projection.} Fix the target radial interval $D$ and put $K=P+\omega_D$. {On every visited interval $R\leq d<2R$ with $R\leq D$, using this same $K$ throughout,} the estimates of~\autoref{prop:unfolded-cap} give
\bse
\be
 B=\beta K+\Obig(e^{-\sigma_*' R^{1/3}}),\qquad
 \operatorname{dist}_{\rm hyp}(q,P\cosh l+\omega_D\sinh l)\lesssim1,\qquad l=\log(d/L).
\ee
{Indeed, summing~\eqref{eq:direction-drift} from $R$ to the start of $D$ gives $|\omega_R-\omega_D|\lesssim e^{-cR^{1/3}}$, with a constant independent of $D/R$. At $d\asymp R$ the corresponding points at parameter $l$ on the two rays are at distance at most $|\sinh l|\,|\omega_R-\omega_D|$, by the hyperbolic cosine law. The factor $|\sinh l|\lesssim R/L$ is absorbed by the exponential.} Write $\widetilde a=U^{-1}\va=dq$ and denote by $\Pi$ the orthogonal projection onto $\{P,\omega_D\}^{\perp_G}$. For the unfolded active normal $W=U^{-1}w_A$ (with the wall index understood), one has
\be
 |\Pi W|\lesssim1,\qquad |G(K,W)|\lesssim L/R .
\ee
\ese
In fact $G(W,W)=2$ and $|G(q,W)|=z/d\lesssim1$. Thus $W$ has bounded components in an orthonormal Lorentz frame at $q$, hence also at the comparison point a bounded distance away. There the transverse frame is unchanged and $K$ has components of size $e^{-l}$.

\vskip.2cm
\noindent{\bf 2.} \emph{Variation of the transverse displacement and the null component.} Between changes of $U$, $\del_t \widetilde a=B+\tfrac12\chi(z/\hsub)(v-\operatorname{sgn}(v)\mu)W$ on a passage, and $\del_t \widetilde a=B$ elsewhere. {It suffices to integrate the difference $\mu-|v|$. On any observed portion $I$ of a passage in this shell the normal equation gives}
\bse
{
\bel{eq:integrated-normal-difference}
 \int_I (\mu-|v|)\,dt
 \leq\int_I\frac{\mu^2-v^2}{\mu}\,dt
 =\Bigl[\frac v\mu\Bigr]_{\inf I}^{\sup I}
   +\int_I\Bigl(\frac{v\del_t\mu}{\mu^2}-\frac{w_A\cdot F}{\mu}\Bigr)\,dt
 \leq 2+C e^{-cR^{1/3}} .
\ee
Indeed $|v|\leq\mu$, the duration is $\Obig(R^2)$ and $\mu$ has an inverse polynomial lower bound by Step~{\bf 2} of~\autoref{thm:cusp-closure}. The force $F$ and $\del_t\mu$ are exponentially small by the identities following~\eqref{eq:unfolded-incoming} and Step~{\bf 2} of~\autoref{prop:unfolded-cap}. The quotient $v/\mu$ is smooth at the turn. The bound holds with either endpoint inside the passage.\par}

{On the two sides of the turn the unfolded normal $W$ changes sign, while its two projected bounds in Step~{\bf 1} remain valid. The continuous correction therefore costs $\Obig(1)$ in the transverse projection and $\Obig(L/R)$ in the pairing with $K$. At the turn the jump is $-zW$ with the incoming $W$ and $z=\log(2|C_A|/\mu)\lesssim 1+\log R$.} By~\eqref{eq:position-count} there are $\Obig(R^{2\delta})$ passages including a possible one already in progress. Setting $\lambda=-G(K,\widetilde a)$, we thus obtain
\bel{eq:unfolded-transverse-variation}
 \operatorname{Var}_{R}(\Pi\widetilde a)+(R/L)\operatorname{Var}_{R}\lambda
 \lesssim {R^{2\delta}(1+\log R)}.
\ee
\ese
Here the variation includes the jumps. {The component $\beta K$ contributes to neither term, and the exponentially small error in $B$ is integrated over at most $CR^2$ units of time.}

\vskip.2cm
\noindent{\bf 3.} \emph{A constant phase on the interval.} Initially $|\Pi\widetilde a|\lesssim1$. {Since $\delta>0$, summing the transverse estimate over the dyadic intervals up to $D$ and dividing by $d$ gives $|\Pi q|\lesssim D^{-1+2\delta}(1+\log D)$ there.} The bounded comparison in Step~{\bf 1} gives $-G(q,K)\asymp e^{-l}$ by comparison of the pairing with a future null vector at bounded distance, hence $\lambda\asymp L$. Freeze $\lambda$ at its value $\lambda_D$ when the trajectory first enters the shell. By~\eqref{eq:unfolded-transverse-variation}, $|\lambda-\lambda_D|/L\lesssim {D^{-1+2\delta}(1+\log D)}$, so $|\log(\lambda/\lambda_D)|\lesssim {D^{-1+2\delta}(1+\log D)}$. For $s=\log(d/\lambda_D)$ the identity $G(q,q)=-1$ gives
\be
 2\cosh\operatorname{dist}_{\rm hyp}(q,P\cosh s+\omega_D\sinh s)
 =\lambda/\lambda_D+(1+|\Pi q|^2)\lambda_D/\lambda .
\ee
For $x=\lambda/\lambda_D$, $x+x^{-1}-2=(x-1)^2/x$. {Thus the distance is bounded by $C(|x-1|+|\Pi q|)\lesssim D^{-1+2\delta}(1+\log D)$.} We take $\tau_D=\log(L/\lambda_D)$ and fold. All integrals and jumps were taken only up to the observed radius. Thus the same phase works if contact ends the interval before the next turn or exit.
\end{proof}

\section{Transversality and volume near ridges and cusps}
\label{sec:linearized-transversality}
We study trajectories approaching two walls. We first vary the initial data on a fixed sequence of reflections and compare the impact heights in the solid and cosmological billiards, on a free interval and during a possibly interrupted bounce. We then use hyperbolic volume near ridges and cusps to estimate the angular measure of directions leading to contact. This geometric estimate covers all reflection sequences at once, with separate bounds for the power and logarithmic thresholds. To use it for the Einstein evolution we need the mass of angular caps under the chosen law. We estimate this mass initially in~\autoref{sec:initial-rolling-probability} below and up to first contact in~\autoref{sec:ridge-probability} below.

\subsection{Impact heights and transversality in the solid billiard}
\label{subsec:linearized-impact-parameter}
\label{subsec:solid-transversality}

\paragraph{The order of two impacts.}
For a fixed sequence of reflections we vary the initial position at fixed velocity. The change in impact height measures how the trajectory approaches a ridge. We first derive this local estimate in the solid billiard, then compare it with the variation along a Kasner epoch and during a bounce.

For distinct walls $A,B$ we write $z_i\coloneqq w_i\cdot\va$ and $v_i\coloneqq w_i\cdot\vb$ for $i=A,B$. On an affine flight of the solid billiard the quantity
\be
\label{eq:impact-determinant}
 \beta_{AB}\coloneqq z_Av_B-z_Bv_A
\ee
is constant. If $z_A,z_B>0$ and $v_A,v_B<0$, the times $\tau_i\coloneqq-z_i/v_i$ needed to reach the two walls along the affine continuation satisfy $\beta_{AB}=v_Av_B(\tau_B-\tau_A)$. Thus $\beta_{AB}>0$ selects $A$ first among these two walls. A third wall may be reached earlier. For $v_A\ne0$, the height of $B$ at the affine intersection with $A$ is
\be
\label{eq:affine-impact-height}
 h_{AB}^{\rm aff}\coloneqq-\frac{\beta_{AB}}{v_A}=z_B-\frac{v_B}{v_A}z_A .
\ee
For a fixed initial position $\va_0=\va(\sigma_0)$ and the ordered product $U_q$ of the first $q$ reflections on the chosen branch, the condition $|h_{AB}^{\rm aff}|\leq\delta$ therefore cuts out a cone in the initial velocities $\vb_0=\vb(\sigma_0)$. By unfolding we obtain
\be
\label{eq:affine-impact-cone}
 \bigl|(w_A\cdot U_q\va_0)(w_B\cdot U_q\vb_0)-(w_B\cdot U_q\va_0)(w_A\cdot U_q\vb_0)\bigr|
 \leq\delta\,|w_A\cdot U_q\vb_0|.
\ee
Both sides are homogeneous of degree one in $\vb_0$. We restrict this cone to future null velocities for which the prescribed flight reaches $A$ next. The factor $|v_A|$ on the right is essential near tangency. At a first disagreement of two flights starting from the same $\va_0$ with the same preceding product $U$, the determinant is the linear form
\bse
\bel{eq:first-disagreement}
 \beta_{AB}(b)=(w_A\cdot U\va_0)(w_B\cdot Ub)-(w_B\cdot U\va_0)(w_A\cdot Ub).
\ee
The terms containing the flight time cancel. Suppose the first ray hits $A$ with $z_B\geq h_+>0$ and the second hits $B$ with $z_A\geq h_->0$. Subtracting the determinants at impact gives
\be
 \|\beta_{AB}\|_{\rm op}\,|\vb_0^+-\vb_0^-|\geq |v_A^+|h_++|v_B^-|h_- .
\ee
\ese
For equal initial speeds, division by this speed and the operator norm gives a lower bound for the chordal distance of the directions. Preserving this separation in the smooth billiard requires comparing the two transported errors on the scale of the gap, as in~\eqref{eq:angular-increment-pair}.

\paragraph{Transversality with respect to the initial position.}
To complement the upper bounds in~\autoref{sec:linearized-return-maps}, we seek a variation transverse to a ridge. In the solid billiard, the two normals to a finite ridge span a spacelike plane, since $w_A\cdot w_B$ is either $0$ or $-1$. This gives a lower bound uniform in the product of reflections.

\begin{proposition}[Transversality of the affine impact height]\label{prop:linear-solid-impact-transverse}
In the solid billiard fix a nonzero future null velocity $\vb_0$. Vary $\va_0$ in an open set preserving the first $q$ reflections and the next flight. Let $A,B$ meet at a finite ridge and assume $v_A\ne0$ on this flight. In the Euclidean norm on covectors one has
\be
\label{eq:impact-transverse-bounds}
 |d_{\va_0}\beta_{AB}|^2\geq(2-|w_A\cdot w_B|)(v_A^2+v_B^2),\qquad
 |d_{\va_0}h_{AB}^{\rm aff}|^2\geq 2-\frac12(w_A\cdot w_B)^2 .
\ee
\end{proposition}

On this set $h_{AB}^{\rm aff}$ is affine in $\va_0$. Along each line parallel to its Euclidean gradient, the part where $|h_{AB}^{\rm aff}|\leq\delta$ has length at most $2\delta/\sqrt{2-(w_A\cdot w_B)^2/2}$. The bound is uniform even for small $|v_A|$. The gradient is taken with respect to the initial position at fixed velocity. Its direction can depend on the trajectory and need not be tangent to the constraint set. A prescribed variation can be tangent to a level set of the height. For asymptotic walls, $w_A\cdot w_B=-2$ and both lower bounds degenerate.

\begin{proof}
\bse
By the linearized unfolding formulas~\eqref{equa-solid-lin}, the vectors associated by $G$ with the two covectors are $U_q^{-1}(v_Bw_A-v_Aw_B)$ and $U_q^{-1}(w_B-(v_B/v_A)w_A)$, respectively. Since $G^{ij}=\delta^{ij}-1/(n-1)$, the squared Euclidean norm of each covector dominates the Lorentzian square of its associated vector. The map $U_q$ preserves $G$, so for the first covector we obtain
\be
 |d_{\va_0}\beta_{AB}|^2\geq 2v_A^2+2v_B^2-2(w_A\cdot w_B)v_Av_B
 \geq (2-|w_A\cdot w_B|)(v_A^2+v_B^2).
\ee
For the second covector, completing the square gives
\be
 |d_{\va_0}h_{AB}^{\rm aff}|^2\geq
 2\Bigl(\frac{v_B}{v_A}-\frac{w_A\cdot w_B}{2}\Bigr)^2+2-\frac{(w_A\cdot w_B)^2}{2}.\qedhere
\ee
\ese
\end{proof}

\paragraph{Two heights at fixed radial time.}
We now vary a scalar parameter $\theta$ of the initial data. For either flow, on a $C^1$ portion with $\rho=(-G(\va,\va))^{1/2}>0$ and $Y=-G(\va,\vb)>0$, we set $u\coloneqq\log\rho$, $H\coloneqq(z_A,z_B)$ and $Z\coloneqq H/\rho$. Since $\del_t u=Y/\rho^2$, the chain rule gives $\del_u Z=(\rho^2/Y)\del_t Z$ and $\del_\theta Z|_u=\del_\theta Z|_t-(\del_t Z)(\del_\theta u|_t)/\del_t u$. The correction in the second column is parallel to the first. The two factors $1/\rho$ from normalization cancel $\rho^2$, giving
\bel{eq:two-height-jacobian}
 J\coloneqq\bigl|\det(\del_u Z,\del_\theta Z|_u)\bigr|
 =\frac{\rho^2}{Y}\bigl|\det(\del_t Z,\del_\theta Z|_t)\bigr|
 =\frac1Y\bigl|\det(\del_t H-H\del_t u,\del_\theta H-H\del_\theta u)\bigr|.
\ee
In the last determinant we differentiate in $\theta$ at fixed $t$. On an affine flight varied at fixed velocity, $\det(\del_t H,\del_\theta H)=-\del_\theta\beta_{AB}$. The two radial corrections in~\eqref{eq:two-height-jacobian} explain why a lower bound for $|\del_\theta\beta_{AB}|$ alone does not give one for $J$. The formula applies on each regular portion up to interruption, without division by a normal velocity.

\paragraph{Angular variations in the solid billiard.}
We fix the initial normalized position $P$ and radius $\rho_0$. By~\autoref{prop:solid-hyperbolic-geodesics}, the unfolded position is $P\cosh s+\omega\sinh s$, where $s=u-\log\rho_0$ and $\omega$ belongs to the unit tangent sphere $S_P$ at $P$. On an open set of directions with fixed itinerary up to $s>0$, the differential at fixed $s$ is $\sinh s$ times the folding isometry on $\{P,\omega\}^{\perp_G}$. Its image is the orthogonal complement of the folded velocity in the tangent space. Here $q=(q_A,q_B)=\del_u Z$ denotes the two radial derivatives, independent of the notation for the number of reflections. Evaluating $J$ on tangent directions $\dot\omega\in T_\omega S_P$, we obtain
\be
 \sup_{|\dot\omega|=1}J^2
 =\sinh^2s\,\bigl|q_A\nabla_{\rm hyp}Z_B-q_B\nabla_{\rm hyp}Z_A\bigr|^2
 \geq \sinh^2s\,(2-|w_A\cdot w_B|)\,|q|^2 .
\ee
Indeed, the combination of gradients is perpendicular to the geodesic velocity, and their Gram matrix is $(w_i\cdot w_j+Z_iZ_j)_{i,j=A,B}$. At a transverse impact with $A$ alone, we extend the incoming branch smoothly to the impact. At $s_A=s_A(\omega)>0$ we have $Z_A=0$ and $q_A\ne0$. Differentiating $Z_A(s_A(\omega),\omega)=0$ gives $d_\omega s_A=-d_\omega Z_A|_s/q_A$. The same Gram matrix then yields
\be
\label{eq:angular-impact-transverse}
 \bigl|d_\omega\bigl(Z_B(s_A(\omega),\omega)\bigr)\bigr|^2
 =\frac{\sup_{|\dot\omega|=1}J^2}{q_A^2}
 =\sinh^2s_A\Bigl(2\Bigl(\frac{q_B}{q_A}-\frac{w_A\cdot w_B}{2}\Bigr)^2
 +2-\frac{(w_A\cdot w_B)^2}{2}+Z_B^2\Bigr).
\ee
For walls meeting at a ridge, the angular differential thus has norm at least $\sqrt{3/2}\sinh s_A$, independently of the incidence angle. The maximizing direction may vary with $\omega$. This calculation concerns the incoming branch at an isolated impact in the solid billiard. In~\autoref{sec:ridge-probability} we must account for the directions available after projection onto the constraints.

\subsection{Comparison of impact heights on Kasner epochs}
\label{subsec:rolling-transversality}

\paragraph{Variation of the impact parameter.}
For the Einstein flow in the billiard gauge a prime denotes a variation at fixed coordinate time and spatial point $x$. Since $\del_t\va=\vb$, the products $v_Av_B$ cancel in $\del_t\beta_{AB}$, and their variations cancel in $\del_t\beta_{AB}^\prime$. We obtain
\bse
\be
 \beta_{AB}'=z_A'v_B-z_B'v_A+z_Av_B'-z_Bv_A',\qquad
 \del_t\beta_{AB}=z_A\del_t v_B-z_B\del_t v_A,
\ee
\be
 \del_t\beta_{AB}'=z_A'\del_t v_B-z_B'\del_t v_A+z_A\del_t v_B'-z_B\del_t v_A'.
\ee
\ese
On a Kasner epoch we use the order-two rolling and wall separation assumptions of~\autoref{lem:linearized-wall-remainder}. In~\eqref{eq:local-pair-norm}, $\mathcal V_2$ bounds the basic variations and their spatial derivatives of differential order at most two. The rate $\Phi_2^{\mathrm{Kas}}=C_n\Phi_{2,0}e^{-\hsub/2}$ in~\eqref{eq:local-kasner-sources} bounds the acceleration, and multiplication by $\mathcal V_2$ bounds its variation. Varying first the position and then the acceleration in the two products gives, for fixed times $t'\leq t$ in this epoch
\be
 |\beta_{AB}'(t)-\beta_{AB}'(t')|\leq C_n\int_{t'}^t \Phi_{2,0}(s)e^{-\hsub(s)/2}
 \bigl(|\va'(s,x)|+|\va(s,x)|\mathcal V_2(s)\bigr)\,ds .
\ee
\paragraph{Comparison at a fixed entrance time.}
We compare two affine predictions, one from the actual incoming position and velocity and the other from the solid billiard. At a fixed time, differentiating the height~\eqref{eq:affine-impact-height} gives
\be
\label{eq:affine-impact-differential}
 (h_{AB}^{\rm aff})'=z_B'-\frac{v_B}{v_A}z_A'
 -\frac{z_A}{v_A}\Bigl(v_B'-\frac{v_B}{v_A}v_A'\Bigr).
\ee
We use the same lower bound $\nu>0$ twice, first to compare the two affine predictions and then to follow the actual height to the crossing time. Neither estimate is uniform as $\nu$ tends to zero.

\begin{lemma}[Comparison of the derivatives of two impact heights]\label{lem:linear-impact-transfer}
Let $(\va,\vb)$ and $(\bar\va,\bar\vb)$ be two sets of incoming data depending differentiably on a real parameter. Assume $|\va|,|\bar\va|\leq L$, $|\vb|,|\bar\vb|\leq B_0$, and assume $v_A,\bar v_A$ have the same sign and magnitude at least $\nu>0$. For the corresponding affine heights $h,\bar h$ one has
\be
\aligned
 |h'-\bar h'|&\lesssim_n
 \Bigl(1+\frac{L+B_0}{\nu}+\frac{LB_0}{\nu^2}\Bigr)
 \bigl(|\va'-\bar\va'|+|\vb'-\bar\vb'|\bigr)\\
 &\quad+\Bigl(\frac1\nu+\frac{L+B_0}{\nu^2}+\frac{LB_0}{\nu^3}\Bigr)
 \bigl(|\va-\bar\va|+|\vb-\bar\vb|\bigr)\bigl(|\bar\va'|+|\bar\vb'|\bigr).
\endaligned
\ee
\end{lemma}

\begin{proof}
The first coefficient bounds $dh$ by~\eqref{eq:affine-impact-differential}. Differentiating $v_B/v_A$, $z_A/v_A$ and $z_Av_B/v_A^2$ gives the second bound for the Hessian. The common sign keeps $|v_A|\geq\nu$ on the entire segment. We apply the first bound to the difference of the variations and the mean value theorem to the difference of the differentials acting on the barred variation.
\end{proof}

\paragraph{The height at a moving time.}
We follow the actual trajectory until $z_A$ reaches a prescribed level. The variation of the hitting time is included in $h_Z^\prime$. It produces no boundary term in the error integral because $z_A-Z$ vanishes at the crossing.

More generally, at a transverse crossing $z_A(t,\theta)=Z(t,\theta)$ with $t=t(\theta)$, differentiating this identity and then the observation $F$ gives
\bel{eq:moving-level-total}
 \frac{d}{d\theta}F(t(\theta),\theta)=\del_\theta F-\del_t F\,
 \frac{\del_\theta z_A-\del_\theta Z}{v_A-\del_t Z}.
\ee
A fixed level at a turn can fail this test. The fixed-time formula~\eqref{eq:turn-differentiation} still applies to the frozen profile.

\begin{lemma}[Variation at a fixed height of the first wall]\label{lem:linear-impact-level}
Fix a common entrance time $t_i$, independent of the variation, in a Kasner epoch of the cosmological billiard and a level $Z$ independent of the variation. Let $t_Z$ be the first subsequent time at which $z_A=Z$. Assume the crossing persists under the variation and the interval $[t_i,t_Z]$ stays in the epoch. On this interval assume $|v_A|\geq\nu>0$, $|\vb|\leq B_0$ and $|z_A-Z|\leq L$. Define
\be
 h_Z^{\rm aff}(t)\coloneqq z_B(t)-\frac{v_B(t)}{v_A(t)}\bigl(z_A(t)-Z\bigr),\qquad h_Z\coloneqq z_B(t_Z).
\ee
For the variation of $h_Z$ at the moving time and all other variations at fixed coordinate time, one has
\be
\label{eq:level-impact-bounds}
\aligned
 |h_Z-h_Z^{\rm aff}(t_i)|&\lesssim_n L\Bigl(\frac1\nu+\frac{B_0}{\nu^2}\Bigr)\int_{t_i}^{t_Z}|\del_t\vb|\,dt,\\
 |h_Z'-(h_Z^{\rm aff})'(t_i)|&\lesssim_n
 \Bigl(\frac1\nu+\frac{B_0}{\nu^2}\Bigr)\int_{t_i}^{t_Z}
 \bigl(|\va'|\,|\del_t\vb|+L|\del_t\vb'|\bigr)\,dt\\
 &\quad+L\Bigl(\frac1{\nu^2}+\frac{B_0}{\nu^3}\Bigr)\int_{t_i}^{t_Z}|\vb'|\,|\del_t\vb|\,dt .
\endaligned
\ee
\end{lemma}

\begin{proof}
\bse
We set $r\coloneqq v_B/v_A$. Since $\del_t z_B-r\del_t z_A=0$ and $h_Z^{\rm aff}(t_Z)=h_Z$, integration gives
\be
 h_Z-h_Z^{\rm aff}(t_i)=-\int_{t_i}^{t_Z}(z_A-Z)\del_t r\,dt .
\ee
The lower endpoint $t_i$ is fixed, and the integrand vanishes at $t_Z$. Differentiation therefore yields
\be
 h_Z'-(h_Z^{\rm aff})'(t_i)=-\int_{t_i}^{t_Z}\bigl(z_A'\del_t r+(z_A-Z)\del_t r'\bigr)\,dt .
\ee
\ese
The first and second derivatives of $\vb\mapsto v_B/v_A$ are bounded by $C_n(\nu^{-1}+B_0\nu^{-2})$ and $C_n(\nu^{-2}+B_0\nu^{-3})$, respectively. Applying the chain rule to $\del_t r$ and $\del_t r'$ proves both estimates.
\end{proof}

\paragraph{Width of the set of parameters.}
For a fixed itinerary and initial velocity in the solid billiard, a fixed level $Z$ adds the constant $Zv_B/v_A$ to~\eqref{eq:affine-impact-height}, leaving~\eqref{eq:impact-transverse-bounds} unchanged. For the actual trajectory we repeat the proof of~\autoref{lem:linear-impact-transfer} for $h_Z^{\rm aff}$. In~\eqref{eq:affine-impact-differential} we replace $z_A$ by $z_A-Z$ while $z_A'$ is unchanged. The differential and Hessian depend on position only through this shifted component. Thus $L$ need only bound $|z_A-Z|$ and $|\bar z_A-Z|$, which also bounds the component on the segment by convexity. For the error accumulated after entry we use the crossing estimates~\eqref{eq:level-impact-bounds} of~\autoref{lem:linear-impact-level} and the acceleration bounds of~\autoref{lem:linearized-wall-remainder}.

We orient a line of variation as in~\autoref{prop:linear-solid-impact-transverse}. Fix an interval of this line on which the branch and the crossing persist. Suppose throughout this interval that the derivative of the solid height is $c>0$ and the two errors in the derivative sum to at most $c/2$. Integrating $h_Z'\geq c/2$ shows that the part of this interval where $|h_Z|\leq\delta$ has length at most $4\delta/c$. Applying this estimate to constrained data requires a transverse variation through the projection, bounds on the duration and inverse normal speed, and control of the parameter density and the number of intervals. During a bounce the normal velocity can vanish or the passage can stop before the crossing. We therefore compare heights at each time reached.

\subsection{First contact during a bounce}
\label{subsec:linearized-first-contact}

\paragraph{Comparison up to an interruption.}
We compare the sum of two heights at each time reached during the passage with the corresponding sum along the frozen trajectory. The actual trajectory need only reach the time of contact. The coefficient $d_{AB}=1+(w_A\cdot w_B)/2$ of the normal displacement vanishes for asymptotic walls. The second comparison below concerns a variation on a common time interval.

\begin{proposition}[First contact without division by the normal speed]\label{prop:linear-finite-contact}
Fix distinct dominant walls $A,B$ and consider a bounce against $A$ along the normal line labelled $x_*$ in the billiard gauge. Write $z_A=w_A\cdot\va$ and $v_A=w_A\cdot\vb$. Fix an entrance time $t_i$ and an upper bound $\Delta t$ on the time elapsed since the entrance. Assume $C_A\ne0$ from $t_i$ to the time under consideration. Let $\va_{\rm fro}$ be the frozen solution of~\autoref{def:frozen-single-wall} with matching entrance data. For the projection onto the tangent plane of wall $A$ one has $P_A X=X-(w_A\cdot X)w_A/2$ and $\mu=(v_A^2+4C_A^2W_A)^{1/2}$, where $W_A=e^{-2z_A}$. Define the normal coefficient $d_{AB}$ and recall the remainder in the velocity equation by writing
\be
 d_{AB}\coloneqq 1+\frac12w_A\cdot w_B,\qquad
 \term^{\neq A}_2=\del_t\vb-2C_A^2W_A w_A .
\ee
\bei
\item At every time $t$ reached during this passage one has
\be
\label{eq:pair-height-comparison}
\bigl|(w_A+w_B)\cdot(\va-\va_{\rm fro})(t)\bigr|\leq\int_{t_i}^t(t-s)\Bigl(
 |w_B\cdot P_A\term^{\neq A}_2|
 +2|d_{AB}|\bigl(|w_A\cdot\term^{\neq A}_2|+\mu\bigl|\del_t\log|C_A|\bigr|\bigr)
 \Bigr)(s)\,ds .
\ee
\item Fix $H$ and let $m_{\Delta t}$ be the minimum of $(w_A+w_B)\cdot\va_{\rm fro}$ on $[t_i,t_i+\Delta t]$. Suppose there is a first time reached in this interval at which $(w_A+w_B)\cdot\va\leq H$, allowing $t_i$ itself. If the right-hand side of~\eqref{eq:pair-height-comparison} is at most $\delta$ up to that time and $m_{\Delta t}>H$, then one has $H<m_{\Delta t}\leq H+\delta$. For all such passages with common $t_i,z_A(t_i),\vb(t_i),C_A(t_i),\Delta t,H$ and a common bound $\delta$, the initial coordinate $w_B\cdot P_A\va(t_i)$ lies in an interval of length at most $\delta$.
\eei
\end{proposition}

This interval bounds only the \emph{excess} over the frozen contact set. Passages with $m_{\Delta t}\leq H$ require a separate estimate. For instance, if $\Delta t,|C_A|,|C_A|^{-1},\mu$ are bounded by $e^{o(H_0)}$ and $|\term^{\neq A}_2|+|\del_t C_A|\leq e^{-\eta H_0+o(H_0)}$ on an isolated passage at height scale $H_0\to+\infty$, with $\eta>0$, then the width is at most $e^{-\eta H_0+o(H_0)}$. For a moving threshold the relevant quantity is the difference between the height sum and the threshold. In particular, if the threshold varies with the initial data, its derivative enters the transversality estimate.

\begin{proof}
\bse
We decompose the sum as $(w_A+w_B)\cdot\va=w_B\cdot P_A\va+d_{AB}z_A$. The frozen tangential motion is affine, so the tangential error is the integral of $(t-s)w_B\cdot P_A\term^{\neq A}_2(s)$. The normal acceleration in the frozen equation depends on $C_A$ through $C_A^2$. Thus for either sign we use $c=\log|C_A|$, with $\del_s c=(\del_s C_A)/C_A$. At each $s\in[t_i,t]$ we evolve the frozen equation from $(z_A(s),v_A(s),c(s))$ for the remaining time $t-s$. We denote the predicted normal height at $t$ by $\widehat z(t,s)$. For this profile restarted at $s$, the derivative in the initial velocity is $\mathcal M_{12}$ in the notation of~\autoref{lem:linear-bounce-kernel}. The derivative in $c$ is $1-\mathcal M_{11}$, since increasing $c$ and the initial height by the same amount translates the whole profile by that amount. Differentiating in $s$ cancels the frozen vector field against the change in duration. We obtain
\be
 \del_s\widehat z(t,s)=\mathcal M_{12}\,w_A\cdot\term^{\neq A}_2(s)
 +(1-\mathcal M_{11})\del_s c(s).
\ee
Here $Y$ denotes the scalar phase at $s$. Thus $T_Y=\tanh Y=v_A(s)/\mu(s)$, $F_Y=1-T_Y^2$, $X=Y+\mu(s)(t-s)$ and $T_X=\tanh X$. The identities $\mu(s)\mathcal M_{12}=(X-Y)T_XT_Y+T_X-T_Y$ and $1-\mathcal M_{11}=T_Y(T_Y-T_X)+(X-Y)T_XF_Y$, together with $|T_X-T_Y|\leq X-Y$, yield
\be
 |\del_s\widehat z(t,s)|\leq 2(t-s)\bigl(|w_A\cdot\term^{\neq A}_2(s)|+\mu(s)|\del_s c(s)|\bigr).
\ee
Since $\widehat z(t,t_i)=w_A\cdot\va_{\rm fro}(t)$ and $\widehat z(t,t)=z_A(t)$, integration proves~\eqref{eq:pair-height-comparison}. At contact the frozen height sum at the same time is at most $H+\delta$, so $m_\Delta t\leq H+\delta$. Finally, the affine tangential motion gives
\be
 m_\Delta t=w_B\cdot P_A\va(t_i)+
 \min_{0\leq s\leq \Delta t}\bigl(s\,w_B\cdot P_A\vb(t_i)+d_{AB}\,w_A\cdot\va_{\rm fro}(t_i+s)\bigr).
\ee
\ese
The prescribed entrance quantities and $\Delta t$ determine the minimum on the right. The forms $w_B\cdot P_A$ and $w_A$ are independent by~\autoref{lem:edge-basis}. The first term thus enters with coefficient one, giving the desired width.
\end{proof}

\paragraph{Transverse variations on an incoming slice.}
We prescribe a variation at the entrance. Its realization by a variation of constrained initial data is a separate issue. The following comparison uses only the portion of the passage actually reached.

\begin{proposition}[A transverse variation during a single passage]\label{prop:linear-transverse-finite-passage}
Under the assumptions of~\autoref{prop:linear-finite-contact}, let $M_0$ bound $\mu$ on the observed portion of $[t_i,t_i+\Delta t]$. As in~\autoref{prop:linear-frozen-flow}, write $c=\log|C_A|$, $Y=(z_A-c,v_A)$ for the shifted normal variables and $g=(-\del_t c,w_A\cdot\term^{\neq A}_2)$ for their source. With $f_b=(\term^{\neq A}_2)'$ one has $g'=(-\del_t c',w_A\cdot f_b)$ and $c'=C_A'/C_A$. Along the same normal line consider a linearized solution whose variations at fixed coordinate time satisfy
\be
 z_A'(t_i)=0,\qquad z_B'(t_i)=1,\qquad \vb'(t_i)=0,\qquad C_A'(t_i)=0 .
\ee
At each time $t\in[t_i,t_i+\Delta t]$ reached during the passage one has
\be
\aligned
 |(w_A+w_B)\cdot\va'(t)-1|
 &\lesssim_n \int_{t_i}^t\bigl((t-s)|f_b(s)|+|\del_s c'(s)|\bigr)\,ds\\
 &\quad+(1+M_0)(1+\Delta t)\int_{t_i}^t |g'|\,ds
 +(1+M_0)^4(1+\Delta t)^3\int_{t_i}^t |g|\,|Y'|\,ds .
\endaligned
\ee
In particular, if the right-hand side including the implicit constant is at most $1/2$, then $(w_A+w_B)\cdot\va'(t)\geq1/2$.
\end{proposition}

If this lower bound holds uniformly in the parameter and at every time of a common compact interval, increasing the parameter by $\Delta>0$ increases the minimum of the height sum by at least $\Delta/2$. Indeed, the inequality holds at every fixed time and passes to the minimum. The minimizing time need not be unique. For a stopping time depending on the parameter, \autoref{prop:linear-finite-contact} still bounds the excess over the frozen contact set. To estimate its probability by this method at successive returns, we would also need the distribution of the transverse coordinate after projection onto the constraints, the mass of the frozen contact set and a bound for passages with no shared entrance slice. We return to these conditions for variations of Gaussian data in~\autoref{sec:angular-distribution}.

\begin{proof}
We apply the proof of~\autoref{prop:linear-frozen-flow} on $[t_i,t]$ with the upper limit $t$ in both integrals. It only differentiates the frozen flow for durations $t-s$, $t_i\leq s\leq t$. Since $Y^\prime(t_i)=0$, the frozen normal variation vanishes. The comparison therefore bounds $z_A'-c'$ by the last two integrals with their coefficients. Also $c'(t_i)=0$, so $|c'(t)|\leq\int_{t_i}^t|\del_s c'|\,ds$. The tangential velocity variation vanishes initially. Integrating the tangential equations~\eqref{linearized-normal-bounce} twice gives
\be
 w_B\cdot P_A\va'(t)=1+\int_{t_i}^t(t-s)\,w_B\cdot P_A f_b(s)\,ds .
\ee
Combining these bounds in $(w_A+w_B)\cdot\va'=w_B\cdot P_A\va'+d_{AB}z_A'$ gives the estimate.
\end{proof}

\subsection{Hyperbolic volume and angular averaging near ridges and cusps}
\label{sec:ridge-geometry}
\label{subsec:solid-volume}

\paragraph{The width of a ridge on the unit hyperboloid.}
We now pass from variations along a fixed branch to an estimate for all directions at once. We use the time spent by a folded geodesic near two walls to convert a volume bound into an angular bound. In dimensions $3\leq n\leq9$ let $p$ be a point of the closed chamber on $\Hbb^{n-1}$, with volume element $dV_{\rm hyp}$. Here $d$ is the Lorentzian radius, equal to $\rho$ along a trajectory. The position $dp$ has total component $dp_{\rm tot}$, where $p_{\rm tot}=\sum_i p^i$. In this subsection we use the square root in~\eqref{eq:rates-ridge}, corresponding to $\gamma=1/2$. We define half the least sum of two heights, the normalized width and the transition band by
\bel{eq:ridge-band}
 m(p)\coloneqq\frac12\min_{A\ne B}(w_A+w_B)\cdot p,\qquad
 h(d,p)\coloneqq\frac{\fsub(dp_{\rm tot})}{d},\qquad
 \mathcal B_d\coloneqq\{p:2h(d,p)\leq m(p)\leq3h(d,p)\}.
\ee
In radial time $u=\log d$ the weight $1/h$ compensates for the duration of a full crossing from $m/h=3$ to $m/h=2$. A visit interrupted inside the band need not have this duration. In dimension $n=3$ a smaller weight suffices at the cusp.

\begin{lemma}[Weighted hyperbolic volume near the ridges]\label{lem:ridge-band}
Let $4\leq n\leq9$. For every $d\geq2$ one has
\bel{eq:ridge-band-volume}
 \int_{\mathcal B_d}\frac{dV_{\rm hyp}(p)}{h(d,p)}
 \lesssim_n
 \begin{cases}
 d^{-1/3},&n=4,\\
 d^{-1/2},&5\leq n\leq9 .
 \end{cases}
\ee
\end{lemma}

\begin{proof}
\bse
We use the coordinates $Z_i=w_i\cdot p$ of~\autoref{lem:edge-basis}. We divide the chamber into regions $\mathcal R_R=\{R\leq\max_i Z_i<2R\}$ for dyadic $R$, with at most a fixed finite number of scales below one. Let $Z_b$ be a largest coordinate. The expansion $p=\sum_i Z_iw^i$ and the causal character of the edges proved in~\autoref{subsec:proof-chamber-future} give
\be
\label{eq:ridge-shell-sizes}
 R\gtrsim_n1,\qquad p_{\rm tot}\asymp_n R,\qquad
 \sum_{i\ne b}Z_i\lesssim_n R^{-1},\qquad h(d,p)\asymp_n\sqrt{R/d}.
\ee
Indeed $p_{\rm tot}\asymp_n R$ by positivity of the total components of all edges, and $p_{\rm tot}^2=1+\sum_i(p^i)^2$. Distinct future causal edges have strictly negative scalar products, including when both are null. In $1=-G(p,p)$ the terms containing $Z_bZ_i$ thus control $R\sum_{i\ne b}Z_i$. On $\mathcal B_d$ the sum of any two coordinates is at least $4h$. Two indices distinct from $b$ give $\sqrt{R/d}\lesssim_n h\lesssim_n 1/R$, hence $R\lesssim_n d^{1/3}$.

We first estimate the volume where two specified coordinates $Z_A,Z_B$ are at most $\epsilon$, with $\epsilon$ smaller than a fixed dimensional constant. Neither can be the largest. We choose $j$ distinct from $b,A,B$, which requires $n\geq4$. In these coordinates the volume is a dimensional constant times $\delta(-G(p,p)-1)\,\prod_i dZ_i$, where $\delta$ is the Dirac distribution. Indeed the change of linear coordinates has constant Jacobian, and in Lorentzian polar coordinates the radial integration of $\delta(r^2-1)r^{n-1}\,dr$ gives $1/2$. For fixed remaining coordinates with $Z_b\geq R$, the derivative $-2G(w^j,p)$ of $-G(p,p)$ in $Z_j$ is at least $-2R\,G(w^j,w^b)>0$ throughout the positive orthant. Thus there is at most one nonnegative root and its Jacobian costs at most $C_n/R$. The length of the interval for $Z_b$ compensates for the factor $R^{-1}$ in the Jacobian. Each of the remaining $n-4$ coordinates ranges over an interval of length at most $C_n/R$. We thus obtain
\be
\label{eq:ridge-shell-volume}
 \operatorname{Vol}_{\rm hyp}\bigl(\mathcal R_R\cap\{Z_A,Z_B\leq \epsilon\}\bigr)
 \lesssim_n \epsilon^2 R^{4-n}.
\ee
On the band, both coordinates attaining the minimum are at most $6h$. For large $d$ we can therefore take $\epsilon=C_n\sqrt{R/d}$, sum over the finitely many pairs and obtain
\be
 \int_{\mathcal B_d\cap\mathcal R_R}\frac{dV_{\rm hyp}(p)}{h(d,p)}
 \lesssim_n d^{-1/2}R^{1/2-(n-4)} .
\ee
\ese
For $n=4$ the largest scale gives $d^{-1/2}(d^{1/3})^{1/2}=d^{-1/3}$. For $n\geq5$ the exponent of $R$ is negative and summation from the smallest scale gives $O_n(d^{-1/2})$. Bounded $d$ gives a compact region by the same upper bound on $R$.
\end{proof}

\paragraph{Volume near a cusp.}
The argument for~\eqref{eq:ridge-shell-sizes} also holds for $n=3$. Without restricting a pair we may eliminate any coordinate other than the largest. The remaining $n-2$ small coordinates give a factor $R^{-(n-2)}$. For $H\geq1$ we sum over $R\gtrsim_n H$ to obtain
\be
\label{eq:chamber-cusp-volume}
 \operatorname{Vol}_{\rm hyp}\{p:p_{\rm tot}\geq H\}\lesssim_n H^{-(n-2)}.
\ee
\paragraph{Counting preimages under folding.}
We let $P$ vary in a fixed compact subset of the chamber interior and write $d\omega$ for spherical area on its unit tangent sphere $S_P$. The fundamental domain in~\autoref{sec:solid} defines $\operatorname{Fold}$ on the entire hyperboloid, including chamber faces. For $\omega\in S_P$ we define the folded geodesic for every $s\in\mathbb R$ by
\be
\label{eq:folded-ray}
 \gamma_\omega(s)\coloneqq\operatorname{Fold}(P\cosh s+\omega\sinh s).
\ee
For $s_0>0$, every interval $I$ of bounded length and every measurable subset $E$ of the chamber we have
\be
\label{eq:folded-occupation}
 \int_{S_P}\int_{I\cap\{|s|\geq s_0\}}\mathbf 1_E(\gamma_\omega(s))\,ds\,d\omega
 \leq C\operatorname{Vol}_{\rm hyp}(E),
\ee
where $C$ depends only on $n$, the compact set, $s_0$ and the bound on $|I|$.

We treat negative times separately by $(s,\omega)\mapsto(-s,-\omega)$. The restriction $|s|\geq s_0$ avoids the singularity of polar coordinates at $P$. The unit tangent sphere has dimension $n-2$. On the positive part write $b=\sup I$. Since $s\geq s_0$ and $0\leq b-s\leq |I|$, the polar density of $ds\,d\omega$ relative to hyperbolic volume is $(\sinh s)^{-(n-2)}\leq C e^{-(n-2)b}$. For any chamber point $p$ and $g\in W(w)$ with $\operatorname{dist}_{\rm hyp}(P,gp)\leq b$, the center $g^{-1}P$ lies in the ball of radius $b$ about $p$. We take a single ball radius smaller than the distance of the initial compact set to every face. The balls about $g^{-1}P$ lie inside distinct chamber interiors by the fundamental domain property in~\autoref{sec:solid}. The volume of the enlarged ball is $O(e^{(n-2)b})$, by integration of the hyperbolic polar density. Comparing volumes gives at most $Ce^{(n-2)b}$ preimages. This cancels the polar factor uniformly in the location of $I$. Chamber boundaries have zero volume and the count is over group elements, counting each element once even when several sequences of reflections represent it.

For a law of bounded angular density, the next estimate controls the integral of the time spent in the band. To estimate the probability of a visit, we will also need a lower bound for occupation time in an enlarged set.
\begin{proposition}[Angular averaging in the solid billiard]\label{lem:solid-angular-mass}
Let $4\leq n\leq9$. Fix $P$ in a compact subset of the chamber interior, $\rho_0\asymp L$ and $D\gtrsim L$, with $L$ sufficiently large. Assume the distribution of $\omega\in S_P$ has density at most $M_L$ relative to $d\omega$. On $D\leq d<2D$, $d\geq\rho_0$, take $p=\gamma_\omega(\log(d/\rho_0))$. For each pair $A\ne B$ and $r>0$, the integral in $du=d(\log d)$ and in the initial directions of the indicator of
\be
 p\in\mathcal B_d,\qquad (w_A+w_B)\cdot p=2m(p),\qquad r\leq h(d,p)<2r
\ee
is at most $CM_Lr^2$, also when observation stops earlier.
\end{proposition}

With the same conditional density bound, averaging over any law of $(P,\rho_0)$ in the indicated range gives the estimate for two wall heights~\eqref{eq:ridge-two-mass} below with $\delta=1$ in the solid billiard. Extending it to the Einstein evolution requires a bound on the distribution of its comparison directions.

\begin{proof}
By the arclength formula~\eqref{equa-at-most-quadr}, we have $ds=du$. Since $h\lesssim_n D^{-1/3}$ on the band, both selected heights tend uniformly to zero as $L$ increases. Starting in the given compact set, we can reach the band only for $s\geq s_0>0$. By~\eqref{eq:ridge-shell-sizes} the possible values of $R$ satisfy $R\asymp Dr^2$, so only a bounded number of dyadic regions occur. In each, both selected heights are at most $12r$. The volume estimate~\eqref{eq:ridge-shell-volume} gives a bound $Cr^2R^{4-n}\lesssim r^2$ for the union over the allowed radii. Applying~\eqref{eq:folded-occupation} to this union proves the estimate. Earlier stopping only decreases the integral.
\end{proof}

\subsection{Geometric exclusion of initial directions}
\label{subsec:geometric-cones}

\paragraph{The ridge threshold for first contact.}
We describe the directions of folded geodesics that reach a neighborhood of two walls, estimate their spherical area and then allow for a nonuniform distribution of directions. We keep $m(p)$ from~\eqref{eq:ridge-band}. For the power law of~\eqref{eq:single-ridge-law} we now take $1/2\leq\gamma<1$ and $h(d,p)=d^{-1}+d^{\gamma-1}p_{\rm tot}^\gamma/(16n^2)$. Given a closed bounded interval $I$ of arclengths, a radial scale $D$ and an error $\varepsilon\geq0$, we define the following subset of $S_P$
\bel{eq:geometric-cones}
 \Ccal_D(P,I,\varepsilon)\coloneqq
 \bigl\{\omega\in S_P:\ \exists\,s\in I,\ \exists\,p\text{ in the closed chamber},\
 m(p)\leq3h(D,p),\ \operatorname{dist}_{\rm hyp}(\gamma_\omega(s),p)\leq\varepsilon\bigr\}.
\ee
The target $p$ can differ from the geodesic point, which allows for the error in comparing the Einstein trajectory with~\eqref{eq:folded-ray}. The corresponding cone consists of the velocities $\lambda(P+\omega)$ with $\lambda>0$ and $\omega\in\Ccal_D(P,I,\varepsilon)$. Equivalently, the unfolded geodesic meets the $\varepsilon$-neighborhood of a reflected copy of the target during $I$. Indeed, if $g\in W(w)$ folds the point at time $s$ into the chamber, applying $g^{-1}$ to the two points in~\eqref{eq:geometric-cones} gives the same distance to $g^{-1}p$. Conversely, folding a point within $\varepsilon$ of any reflected copy of $p$ brings it within $\varepsilon$ of $p$, since folding does not increase distances. This argument also applies on the chamber faces, where several products of reflections may give the same point. The set of directions is compact, since $p$ stays within bounded distance of the compact image of $S_P\times I$.

For the logarithmic choice of $\fsub$ in~\eqref{eq:single-ridge-law}, the same normalization gives the following estimates for large $d,D$
\bel{eq:log-cone-width}
 h_{\log}(d,p)\coloneqq\frac{\fsub(dp_{\rm tot})}{d}
 =\frac1d+\frac{p_{\rm tot}}{16n^2\Lambda(dp_{\rm tot})^\beta},\qquad
 a_D\coloneqq(\log D)^{-\beta}.
\ee
We denote by $\Ccal_D^{\log}(P,I,\varepsilon)$ the set in~\eqref{eq:geometric-cones} with this width. We reserve $h$ for the power law below. For both laws we choose the compression rate as in~\eqref{eq:common-switching} to obtain the same switching levels.

\begin{proposition}[Angular size of the excluded cones]\label{prop:geometric-cones}
Let $3\leq n\leq9$, let $P$ vary in a fixed compact subset of the chamber interior and let $I\subset\mathbb R$ be a closed interval of bounded length. Its location may depend on $D$. For $D$ sufficiently large and $0\leq\varepsilon\leq\varepsilon_0$ with $\varepsilon_0$ sufficiently small, one has the following bounds for spherical area on $S_P$.
\bei
\item For the power law~\eqref{eq:single-ridge-law}, $1/2\leq\gamma<1$, one has
\bel{eq:geometric-cone-angle}
 |\Ccal_D(P,I,\varepsilon)|\leq C
 \begin{cases}
 D^{-(1-\gamma)/(1+\gamma)}+\varepsilon,& n=3,\\
 D^{-(1-\gamma)/(1+\gamma)}+\varepsilon(1+\log D),& n=4,\\
 D^{-(1-\gamma)}+\varepsilon,& 5\leq n\leq9 .
 \end{cases}
\ee
\item For the logarithmic threshold~\eqref{eq:log-cone-width} with $\beta>0$ and the fixed shift $\ell_0$ of~\eqref{eq:single-ridge-law} one has
\bel{eq:log-cone-angle}
 |\Ccal_D^{\log}(P,I,\varepsilon)|\leq C
 \begin{cases}
 a_D^{1/2}+\varepsilon,& n=3,\\
 a_D^{1/2}+\varepsilon\bigl(1+\log(1/a_D)\bigr),& n=4,\\
 a_D\log(1/a_D)+\varepsilon,& n=5,\\
 a_D+\varepsilon,& 6\leq n\leq9 .
 \end{cases}
\ee
\eei
The constants and the thresholds for $D,\varepsilon$ depend only on $n$, the compact set, the length bound for $I$ and the fixed parameters $\gamma$ or $(\beta,\ell_0)$ of the selected thickness.
\end{proposition}
For logarithmic thickness the summation in~\eqref{eq:log-cone-sum} uses $\beta>2$ for $n=3,4$ and $\beta>1$ for $5\leq n\leq9$, under the stated uniform bound on the masses of caps.

\begin{proof}
\noindent{\bf 1.} \emph{Time near the target and directions reaching a cusp.}
Let $E$ be closed in the chamber and let $E_r$ denote its closed hyperbolic $r$-neighborhood in the chamber. Fix $0<\ell\leq1$ so that $E_{\varepsilon+\ell}$ stays at distance at least $s_0>0$ from the initial compact set. Since the unfolded geodesic has unit speed and folding is $1$-Lipschitz, a visit to $E_\varepsilon$ at $s\in I$ gives a full interval $[s,s+\ell]$ in $E_{\varepsilon+\ell}$. On it the absolute value of the arclength parameter is at least $s_0$. We apply~\eqref{eq:folded-occupation} on $I+[0,1]$ to obtain
\bse
\bel{eq:cone-occupation}
 \ell\,\bigl|\{\omega\in S_P:\gamma_\omega(s)\in E_\varepsilon
                  \text{ for some }s\in I\}\bigr|
 \leq C\,\operatorname{Vol}_{\rm hyp}(E_{\varepsilon+\ell}).
\ee
This argument includes visits at either endpoint. Only the comparison geodesic is continued beyond a stopping time.

For $E=\{p:p_{\rm tot}\geq H\}$ we take $\ell=1$. Since $|\nabla_{\rm hyp}\log p_{\rm tot}|\leq1$, the enlarged set lies in $\{p:p_{\rm tot}\geq e^{-1-\varepsilon}H\}$. For any fixed upper bound on $\varepsilon$ and sufficiently large $H$, this set stays away from the initial compact set. Thus~\eqref{eq:chamber-cusp-volume} gives an angular bound $CH^{-(n-2)}$.

We choose $H$ so that the width at $p_{\rm tot}\asymp H$ is comparable to $H^{-1}$. This balances $D^{\gamma-1}H^\gamma$ or $a_D H$ with $H^{-1}$. On the dyadic region $\mathcal R_R$ of~\eqref{eq:ridge-shell-sizes} we set
\bel{eq:cone-cusp-scales}
 (H,b_R)\coloneqq
 \begin{cases}
 (D^{(1-\gamma)/(1+\gamma)},D^{\gamma-1}R^\gamma),&\text{for }h,\\
 (a_D^{-1/2},R a_D),&\text{for }h_{\log}.
 \end{cases}
\ee
\ese
These scales serve only to estimate the angular area. For $p_{\rm tot}\leq H$ we have $1\lesssim_n R\lesssim_n H$. The width is comparable to $b_R\lesssim H^{-1}$, since $h(D,p)=D^{-1}+D^{\gamma-1}p_{\rm tot}^\gamma/(16n^2)$ for the power law. In the logarithmic case we use $\Lambda(Dp_{\rm tot})\asymp\log D$ and $D^{-1}=o(a_D)$, by the bound on $H$.

\vskip.2cm
\noindent{\bf 2.} \emph{Two small heights in dimensions $4\leq n\leq9$.}
For $p_{\rm tot}\leq H$ divide the target into dyadic regions and pairs attaining the minimum. On the closure $E$ of each piece at scale $R$, the two selected heights are at most $Cb_R$. Take $\ell=\ell_R=b_R+\varepsilon$. Throughout $E_{\varepsilon+\ell_R}$ the total component stays comparable to $R$ since $\log p_{\rm tot}$ is $1$-Lipschitz. The same two heights are at most $C\ell_R$ even where another pair attains the minimum. Indeed $\operatorname{arcsinh}((w_i\cdot p)/\sqrt2)$ is $1$-Lipschitz because
\bse
\be
 |\nabla_{\rm hyp}(w_i\cdot p)|^2=2+(w_i\cdot p)^2 .
\ee
For large $D$ and small $\varepsilon_0$, the enlarged sets are uniformly separated from the initial compact set, on which every height has a positive minimum. Each meets a bounded number of shells at scales comparable to $R$. By~\eqref{eq:ridge-shell-volume} its volume is at most $C\ell_R^2 R^{4-n}$, even if $\varepsilon>b_R$. Dividing by $\ell_R$ in~\eqref{eq:cone-occupation}, summing over pairs and scales and including the cusp, we bound each angular area by
\be
\label{eq:cone-dyadic-sum}
 C H^{-(n-2)}+C\sum_{1\lesssim_n R\lesssim_n H}\bigl(b_R+\varepsilon\bigr)R^{4-n}.
\ee
\ese
We sum $D^{\gamma-1}R^{4+\gamma-n}$ for the power law and $a_D R^{5-n}$ for the logarithmic law. In both cases the cusp term is bounded by the resulting sum.
\bei
\item For $n=4$ the largest scale gives $D^{\gamma-1}H^\gamma=H^{-1}$ and $a_DH=a_D^{1/2}$, respectively. Each scale costs $O(\varepsilon)$ in comparison error, giving $O(\varepsilon(1+\log H))$ in total.
\item For $n=5$ the exponent $\gamma-1$ is negative and the power sum is $O_\gamma(D^{\gamma-1})$. For the logarithmic threshold every scale contributes $a_D$, giving $O(a_D\log(1/a_D))$. The errors sum to $O(\varepsilon)$.
\item For $6\leq n\leq9$ both exponents of $R$ are negative. The first scales give bounds $O_\gamma(D^{\gamma-1})$ and $O(a_D)$, with total error $O(\varepsilon)$.
\eei
The power estimates need not be uniform as $\gamma$ tends to $1$.

\vskip.2cm
\noindent{\bf 3.} \emph{The cusp and finite vertices in dimension $n=3$.}
\bei
\item Step~{\bf 1} covers $p_{\rm tot}\geq H$. In the cusp with $p_{\rm tot}\leq H$, a target point satisfies $p_{\rm tot}^{-1}\asymp m(p)\lesssim b_R\lesssim H^{-1}$. Thus the entire cusp contribution is bounded by $C/H$ by applying Step~{\bf 1} at a fixed multiple of $H$.
\item On the remaining compact set $m$ vanishes only at the two finite vertices. The two vanishing heights there have Gram determinant $4-(w_A\cdot w_B)^2>0$ and form local coordinates. The target lies within $Cb_1$ of the vertices. Taking $\ell_1=b_1+\varepsilon$ gives an enlarged area at most $C\ell_1^2$, separated from the initial compact set. Division by $\ell_1$ in~\eqref{eq:cone-occupation} gives the angular bound $C\ell_1$.
\eei
Combining these bounds and using $b_1\leq H^{-1}$ proves both estimates.
\end{proof}

\paragraph{Exclusion on successive radial intervals.}
At fixed $p$, both widths decrease with $d$ for large $d$. For a solid trajectory starting at $P$ in the given compact set with $\rho_0\asymp L$ we take $D=2^j\rho_0$, $j\geq0$, and $I_D\coloneqq[\log(D/\rho_0),\log(2D/\rho_0)]$. Every direction reaching $m(p)\leq2h(d,p)$ at some $d\in[D,2D]$ belongs to $\Ccal_D(P,I_D,0)$, and the same inclusion holds for $h_{\log}$ and $\Ccal_D^{\log}$. For fixed $(P,\rho_0)$ we consider a law $\mathbb P$ on $S_P$ with density at most $M_L$ relative to spherical area. We assign a first contact to $[D,2D)$, using the closed intervals for the geometric bound. No independence of successive intervals is needed. For the first contact time $\sigma$ with the power law as in~\eqref{eq:first-central-ridge} below, summing~\eqref{eq:geometric-cone-angle} gives
\bel{eq:solid-cone-sum}
 \mathbb P(\sigma<+\infty)\leq M_L\sum_{j\geq0}|\Ccal_{2^j\rho_0}(P,I_{2^j\rho_0},0)|
 \lesssim M_L
 \begin{cases}
 L^{-(1-\gamma)/(1+\gamma)},&n=3,4,\\
 L^{-(1-\gamma)},&5\leq n\leq9 .
 \end{cases}
\ee
The bound is uniform in $(P,\rho_0)$ and hence holds after averaging with the same conditional density bound. For $\gamma=1/2$ and $n=3$ it also follows by integrating over the band in~\eqref{eq:ridge-band}. Its union over $D\leq d<2D$ has area $\Ocal(D^{-1/3})$ at the cusp with weight one by the full crossing estimate above, and area $\Ocal(D^{-1})$ at the finite vertices with weight at most $C\sqrt D$.

\paragraph{Angular resolution for the comparison.}
We now allow the comparison direction to depend on the radial interval. We fix $P$ and take $D=2^jcL$ with $j\geq0$ and $c>0$ such that $\rho_0\geq cL$ on the initial event. On each interval $[D,2D)$ reached before or at first contact we choose a measurable direction $\omega_D$ at $P$. A contact exactly at $D$ counts in this interval even if it is the last point reached before observation stops. Suppose that at such a contact the normalized position $p$ in the chamber satisfies $m(p)\leq2h(d,p)$ or $m(p)\leq2h_{\log}(d,p)$, respectively, and lies within $\varepsilon_D$ of $\gamma_{\omega_D}(s)$, where $s=\log(d/L)+\tau_D$ and the bound $|\tau_D|\leq B$ is uniform over histories, $L$ and $D$. Taking $I_D\coloneqq[\log(D/L)-B,\log(2D/L)+B]$, we obtain $\omega_D\in\Ccal_D(P,I_D,\varepsilon_D)$ for the power law and $\omega_D\in\Ccal_D^{\log}(P,I_D,\varepsilon_D)$ for the logarithmic threshold.

As in~\autoref{sec:angular-distribution} below, we restrict the initial law to histories reaching the interval and denote its image under the measurable map $\omega_D$ by $\nu_D$. Thus $\nu_D$ is a subprobability, without division by the surviving mass. We can also condition on $P$ and integrate afterwards if the bounds are uniform. For spherical balls of angular radius $0<r\leq1$ we set $M_D(r)\coloneqq\sup_{\omega\in S_P}\nu_D(B_{\rm sph}(\omega,r))/r^{n-2}$. This bound controls cap masses at resolution $r$. Spreading each direction uniformly over its spherical cap of radius $r$ gives a density bounded by $C_n M_D(r)$. By Tonelli and rotational invariance this density at $\omega$ is $\nu_D(B_{\rm sph}(\omega,r))/|B_{\rm sph}(\omega,r)|$, with denominator comparable to $r^{n-2}$. For $s\in I_D$ the angular differential before folding has norm $|\sinh s|\leq C\max(1,D/L)$. Integrating along a spherical arc and folding, we see that the entire cap about an excluded direction lies in the enlarged set, with the same witnessing $s,p$. Consequently
\bel{eq:cone-at-cap-resolution}
 \nu_D\bigl(\Ccal_D(P,I_D,\varepsilon_D)\bigr)
 \leq C_n M_D(r)\,\bigl|\Ccal_D\bigl(P,I_D,\varepsilon_D+C r\max(1,D/L)\bigr)\bigr| .
\ee
The enlargement constant depends only on $B$ and $c$. The same inequality holds for $\Ccal_D^{\log}$. For the power law, if $\varepsilon_D\lesssim D^{-\chi}$ with $\chi>0$, taking $r=D^{-\chi}\min(1,L/D)$ preserves this order of error. Thus the bounds in~\eqref{eq:geometric-cone-angle} are summable over $D$ whenever $M_D(r)$ is bounded uniformly in $D$. A bound on the initial angular density alone need not control $M_D(r)$.

\paragraph{Summation for the logarithmic threshold.}
Suppose $\varepsilon_D\lesssim a_D$ and take $r_D\coloneqq a_D\min(1,L/D)$. The enlarged error in~\eqref{eq:cone-at-cap-resolution} is at most $Ca_D$. In dimension $n=4$ we use $a_D(1+\log(1/a_D))\lesssim a_D^{1/2}$. If $M_D(r_D)\leq M_L$ on every interval, then~\eqref{eq:log-cone-angle} yields
\bel{eq:log-cone-sum}
 \sum_{D=2^jcL,\ j\geq0}\nu_D\bigl(\Ccal_D^{\log}(P,I_D,\varepsilon_D)\bigr)
 \lesssim M_L
 \begin{cases}
 (\log L)^{1-\beta/2},&n=3,4,\quad\beta>2,\\
 (\log L)^{1-\beta}\log\log L,&n=5,\quad\beta>1,\\
 (\log L)^{1-\beta},&6\leq n\leq9,\quad\beta>1 .
 \end{cases}
\ee
Indeed, the numbers $\log D=\log(cL)+j\log2$ are equally spaced. The first term is bounded by the corresponding right-hand side for large $L$. For the remaining terms we compare with the integrals of $x^{-\beta/2}$, $x^{-\beta}\log x$ and $x^{-\beta}$, respectively, from $\log(cL)$ to $+\infty$. The first integral converges for $\beta>2$. The other two converge for $\beta>1$, with the additional factor $\log\log L$ in dimension $5$. In addition to the constants in~\autoref{prop:geometric-cones}, the bound depends only on $c$, $B$ and the bound on $\varepsilon_D/a_D$. The sum bounds the probability of first contact before any competing stop, without any independence assumption between intervals.

For $4\leq n\leq9$, \autoref{prop:phase-comparison} gives the required comparison error $\varepsilon_D\lesssim {D^{-1+2\delta}(1+\log D)}=o(a_D)$ under its hypotheses. In~\autoref{prop:log-band-angular} below we apply~\eqref{eq:cone-at-cap-resolution} before summing. The separate estimate $M_D(r_D)\lesssim1$ for the mixture stopped at the logarithmic threshold comes from~\autoref{prop:angular-increment-comparison} below. {In~\autoref{thm:local-rolling-law} below we keep the three rates of~\eqref{eq:log-cone-sum}.}

\section{Variation and persistence of the dominant wall coefficients}

\label{sec:wall-persistence-higher}

\subsection{Variation of the protected wall coefficients}

\paragraph{Persistence up to the first possible loss.}
We call a coefficient \emph{protected} if no spatial derivative of the wall integral~\eqref{eq:accumulated-impulse} enters its evolution directly. For such a coefficient we start with $|C_B|\geq c_0$ and estimate its total variation up to the first possible contact with $c_0/2$. This fixed threshold differs from the moving threshold $e^{-\hstop(t)}$, which we need on a passage only for its active coefficient.
\bei
\item For $4\leq n\leq9$ every dominant coefficient is protected. Under the uniform bounds below, the variation is smaller than $c_0/2$ for large $L$, since $2+t_0\asymp L^2$. Thus the coefficients stay above $c_0/2>e^{-\hstop(t_0)}$ in absolute value.
\item For $n=3$ this argument protects only $C_3$. At walls $1$ and $2$ the momentum constraint identifies a correction to the product of shear and torsion. We estimate its variation and then each factor separately, including during an unfinished bounce. Even a lower bound for the product allows one factor to be small. We study their ratio across successive alternations in~\autoref{sec:three-transfers}.
\eei
The distinction between the first two estimates of~\eqref{std-rolling-zero} follows directly from~\eqref{eq:spatial-impulse-operator}. Only $\vS_1{}^{n-1},\vS_1{}^n$ at the gravitational wall and $\vT^{m-1}{}_{mj}$, $j\ne m$, at symmetry wall $m$ receive spatial derivatives of $I_i$ directly. At a complete reflection the derivative acts to leading order on the quotient $-u_i/C_i$. All other components can receive this contribution only through a further algebraic interaction, whose rate is integrable.

\Needspace{4\baselineskip}
\begin{proposition}[Total variation of the protected wall coefficients]\label{prop:wall-variation-before-stop}
Let $3\leq n\leq9$. Starting in a Kasner epoch, assume on each normal line the squeezing estimate~\eqref{bound-NGVb-corr}, the separation and radial estimates~\eqref{eq:ann-margin} and~\eqref{eq:ann-radial} with $\fsub(y)\gtrsim\sqrt y$, and the count~\eqref{eq:weighted-entrances}. Assume the decomposition of Step~1 of~\autoref{prop:impulse-gradient} at order zero, with rapidly decreasing discarded terms, including the forces between bounces. At each entrance $l_i$ suppose the shear, torsion and both frame matrices are bounded by $C\qnum(l_i)^{\gamma_{\rm b}}$, $1\leq\gamma_{\rm b}<2$, or by a fixed power of $\log l_i$ times $C$. All constants, including those in the rapid decay estimates, are uniform in the initial scale $L$, the starting time and the normal lines considered. For sufficiently large $t_0$ the following conclusions hold.
\bei
\item If $4\leq n\leq9$ and $|C_B(t_0)|\geq c_0>0$ for every $B$, then for each $B$ one has
\be
 \sup_{x\in\Mcal_t}\int_{t_0}^t|\del_u C_B(u,x)|\,du
 \leq C(c_0,\gamma_{\rm b}){(2+t_0)}^{-(2-\gamma_{\rm b})/6},\qquad
 |C_B(t,x)|\geq c_0/2 \quad(x\in\Mcal_t).
\ee
\item If $n=3$, assume $|C_3(t_0)|\geq c_0$ and, on each passage at $A=1,2$, $|C_A|\geq e^{-\hstop}$ with $e^{\hstop(t)}\lesssim\log t$. Then the same conclusions hold for $B=3$ with the variation bound multiplied by $\log t_0$.
\eei
In both cases the corresponding variation bound holds for every component in the second line of~\eqref{std-rolling-zero} and both frame matrices. One needs the hypotheses only up to the first possible contact of a protected coefficient with the fixed threshold in absolute value.
{For the logarithmic choice in~\eqref{eq:single-ridge-law}, if the entrance bound is $C(\log l_i)^m$ with $m\geq0$, one may replace $(2+t_0)^{-(2-\gamma_{\rm b})/6}$ by $(2+t_0)^{-1/2}(\log t_0)^{m+\beta/2}$. The additional factor for $n=3$ is unchanged.}
\end{proposition}
{For the data of~\autoref{thm:cusp-closure}, \eqref{eq:wall-total-variation-selected} gives the sharper bound $C(2+t_0)^{-1/2+2\delta}$ in dimensions $4\leq n\leq9$. The argument below also applies with just the entrance count~\eqref{eq:weighted-entrances}.}
\phantomsection\label{rates:use:19715}

\begin{proof}
\noindent{\bf 1.} \emph{The integrated force.}
Fix a normal line up to the observation. By causality and the radial estimates we have
\be
 Y\geq(\vatot-|\va|)\vbtot
 \geq\frac{\rho^2}{2\vatot}\vbtot,\qquad
 \vatot\lesssim{(2+t)}^{2/3},\qquad \vbtot\lesssim{(2+t)}^{-1/3}.
\ee
Fix $V\in\Chamberred(w)$ with $V_{\rm tot}=1$. For any interval $I=[v,w]$ in $D\leq2+t\leq2D$, even if it ends inside a bounce, integration of~\eqref{bound-NGVb-corr} gives
\be
 c_n\int_I\Ucal_{\dom}\,du
 \leq G(-V,\vb(v))-G(-V,\vb(w))
 \leq C_n\bigl(\vbtot(v)+\vbtot(w)\bigr)\lesssim D^{-1/3}.
\ee
{Until the first contact the rate $J=2C_A e^{-2w_A\cdot\va}$ satisfies $|J|\leq 2\Ucal_{\dom}/|C_A|$. This gives $4\Ucal_{\dom}/c_0$ when $A$ is protected. At walls $1$ and $2$ for $n=3$ we use $2e^{\hstop}\Ucal_{\dom}$ instead.} The sum of the integrals of $|J|$ is thus bounded, including any last incomplete passage. We take the bound on each normal line before taking a spatial supremum.

\vskip.2cm
\noindent{\bf 2.} \emph{Projection before integration.}
Let $F$ consist of $\vS,\vT$ and both frame matrices, and $L_A$ be the algebraic map in~\eqref{eq:upper-transfer} at wall $A$. The gravitational derivative takes values in shear, on which $L_1$ vanishes. At a symmetry wall $m$ its image has upper index $m-1$ and one lower index $m$. Applying $L_m$ would require an upper index $m$ or two equal lower indices. Thus $L_A\mathcal D_{A,u}=0$. Writing $\mathcal R$ for the discarded terms, we obtain
\be
 \del_u(L_AF)=J L_A(L_AF)+L_A\mathcal R .
\ee
Starting at $l_i$, Gronwall's inequality gives $|L_AF|\lesssim D^{\gamma_{\rm b}/6}$ on the portion considered. Indeed $2+l_i\leq2D$ even for an entrance before the left endpoint. We use~\eqref{eq:weighted-entrances} or the bound by a fixed power of the logarithm, and the integral of $|J|$ from entry is uniformly bounded. Each component under consideration annihilates $\mathcal D_{A,u}J$ by~\eqref{eq:spatial-impulse-operator}. Its variation therefore costs at most $\int_I |J||L_AF|$ plus rapidly decreasing errors. For $D_k=2^k(2+t_0)$ we sum $C D_k^{-(2-\gamma_{\rm b})/6}$ over $k\geq0$, including the factor $1+\log D_k$ when $n=3$. The constant depends on the gap $2-\gamma_{\rm b}$. Taking the supremum after integration along the lines ending in $\Mcal_t$ proves the assertion. For large $t_0$ the bound is strictly less than $c_0/2$, excluding a first contact.
{For logarithmic separation, $\rho^2\gtrsim\vatot^2/(1+\log\vatot)^\beta$ and $\rho^2\asymp D$ give $\vatot\lesssim\sqrt D(1+\log D)^{\beta/2}$. The first inequality of Step~{\bf 1} now gives $\vbtot\lesssim D^{-1/2}(1+\log D)^{\beta/2}$. Applying the same argument with $|L_AF|\lesssim(1+\log D)^m$ proves the sharper bound, since the sum over $D_k$ is bounded by a constant times its first term.}
\end{proof}

{For the first contact test at a single center in dimension $3$, the only leading change of $C_3$ occurs at wall $2$ and involves $\vS_1{}^3$ alone. The weighted estimate~\eqref{eq:three-weighted-W} then suffices for the argument following~\autoref{lem:lamantin-last-update} below. The total variation estimate above also controls the other protected components and both frame matrices.}

\paragraph{Signed sums of derivatives of the incoming normal velocities.}
Fix $X=\ehat_l$ on $\Mcal_v$ and keep the comparison times and wall labels common to all its points. For a free time $v$, summing only over complete reflections at $A$ gives
\be
 \sum_{\substack{r_i\leq v,\ A_i=A\\ \text{reflected}}} X(w_A\cdot\vb)(l_i)
 =G(w^A,X\vb(t_0)-X\vb(v))+\mathcal R_{A,X}(v),
\ee
Indeed $G(w^A,w_B)=\delta^A_B$. The error $\mathcal R_{A,X}$ is the projection of the differentiated reflection defects and the increments on the direct and free portions. Steps~3 and~4 of~\autoref{prop:velocity-input} give their summability. Thus~\eqref{eq:velocity-free-input} bounds every partial sum by $C\qnum(v)$. For $4\leq n\leq9$ the frame entries and $1/C_A$ are bounded and have bounded variation by~\autoref{prop:wall-variation-before-stop}, since $|\del_t(1/C_A)|\leq4|\del_t C_A|/c_0^2$. Summation by parts gives the same bound when the spatial derivative acts on the numerator of $-u_i/C_i$. Derivatives of $1/C_i$ still have to be estimated. On an unfinished passage we differentiate $I_i(v)$ only up to the observation.

\subsection{Corrected shear and torsion components in the dual basis}

For each shear or torsion component $F$ receiving a spatial derivative directly, we list the responsible wall $A$ and the signed differentiating field $X$. The vector field is evaluated at the indicated time. The sign is chosen so that the differentiated term in $\del_t F$ at wall $A$ is $-X(2C_Ae^{-2w_A\cdot\va})$.
\bel{eq:dual-list}
\begin{array}{c|c|c}
 F&A&X\\ \hline
 \vT^{m-1}{}_{mj}\quad(2\leq m\leq n,\ 1\leq j\leq n,\ j\neq m)&m&\ve_j\\
 \vS_1{}^{n-1}&1&\ve_n\\
 \vS_1{}^n&1&-\ve_{n-1}
\end{array}
\ee
We use antisymmetry for reversed lower indices. With the vectors of~\autoref{lem:edge-basis} put $p_A=G(w^A,\vb)$. Since $G(w^A,w_B)=\delta^A_B$, $p_A$ isolates the velocity change at wall $A$ even when other walls intervene. To cancel the spatial derivative of the wall height we define the \niceword{corrected component} wherever $C_A\ne0$ by
\bel{eq:dual-correction}
 F^{\rreg}=F+\frac{X p_A}{C_A}.
\ee
For $\vS_1{}^{n-1}$ this gives~\eqref{renormalize-vS-1-n-1}. The correction in~\autoref{sec:pointwise-estimates} uses the normal to a single wall during one passage. Here we keep the dual vector fixed. With $W_A=e^{-2w_A\cdot\va}$ the differentiated terms at $A$ give
\be
 -X(2C_AW_A)+C_A^{-1}X(2C_A^2W_A)=2W_A\,XC_A .
\ee
The derivative of the coefficient remains, as do the terms from $\del_t X$ and $\del_t C_A$. At other walls duality removes the dominant force from $\del_t p_A$ but does not freeze $X$ or $C_A$. For $n=3$ we return to the product of the first two coefficients in~\autoref{sec:three-transfers} below.

\Needspace{10\baselineskip}
\section{Vacuum initial data in the rolling regime}
\label{sec:initial-vacuum}

\subsection{Reconstruction in the Iwasawa frame}
We construct vacuum data satisfying the initial rolling conditions with strict margins on a fixed spatial ball. We use these data as centers for probability laws on the constraint set in Sections~\ref{sec:projection} and~\ref{sec:initial-rolling-probability} below. We first recover the \STabLe\ variables from the metric and the second fundamental form. For $4\leq n\leq9$ we prescribe nonzero adjacent shear components and a nonzero bracket of the Iwasawa frame in~\autoref{prop:balanced-initial} below. For $n=3$ the momentum constraint couples this bracket to an adjacent shear. In~\autoref{prop:three-start} below we vary two metric exponents at constant volume density to balance the constraint and obtain a nonzero transverse derivative of the velocity.

Fix a smooth reference frame $\ehat$ on the region under consideration. Near a pair $(g,\vK)$ with $g$ positive definite, the map from the data in $H^m\times H^{m-1}$ to the initial \STabLe\ variables in $C^0$ is locally Lipschitz, $m>n/2+2$. Indeed, Gram--Schmidt orthogonalization and~\eqref{STab-expr} use algebraic operations and logarithms with positive arguments. The torsion coefficients also involve first spatial derivatives of the frame. Sobolev embedding gives the claim, and increasing $m$ gives the corresponding estimates for any fixed number of derivatives. The Iwasawa and commutator constraints hold by construction.

In each fixed chart write $d\vol_{\ehat}=\omega_{\ehat}\,dx$. The billiard-time gauge~\eqref{billiard-time-gauge} and~\eqref{equa-notre-hache} give $\vL=\hache=\sqrt{\det g}/\omega_{\ehat}$ directly, with $\omega_{\ehat}>0$ fixed.

\begin{proposition}[Gevrey regularity of the initial \STabLe\ variables]\label{prop:projection-Gevrey-lapse}
Let $s>1$ and let $\Mcal$ be a compact Gevrey-$s$ manifold, possibly with boundary, with a fixed positive Gevrey-$s$ density. For metrics with a uniform Gevrey-$s$ bound at radius $r>0$ and a common positive lower bound, there is a radius $0<r_*<r$ at which one has
\be
\aligned
 \|\vL(g)\|_{s,r_*;\Mcal}+\|\vL(g)^{-1}\|_{s,r_*;\Mcal}&\leq C,\\
 \|\vL(g_1)-\vL(g_2)\|_{s,r_*;\Mcal}&\leq C\|g_1-g_2\|_{s,r;\Mcal}.
\endaligned
\ee
The difference estimate also holds for $\vL^{-1}$. The constants depend only on $s,r$, the finite atlas, the density, the metric bound and the uniform bound on the inverse metric in $C^0$. With a fixed Gevrey-$s$ frame and a uniform bound on $\vK$ at radius $r$, one obtains Lipschitz continuity of all the initial \STabLe\ variables in $(g,\vK)$ at a possibly smaller radius, with constants depending also on the frame and this bound.
\end{proposition}
\begin{proof}
The determinant stays uniformly positive along the segment joining $g_1$ to $g_2$. We apply the Gevrey product and composition estimates to the determinant, square root and inverse, and integrate their differentials along this segment for the difference bounds. A finite atlas gives a common radius. The same argument applies to the positive pivots in Gram--Schmidt orthogonalization and to~\eqref{STab-expr}. A further reduction of radius bounds the derivative in the frame brackets.
\end{proof}

The estimates uniform in the scale $L$ concern the rescaled \STabLe\ variables in~\eqref{eq:unscaled-start} below. Indeed, for $4\leq n\leq9$ we shall have $g(\ve_i,\ve_i)=e^{-2iL}$, so the ellipticity constants deteriorate with $L$. In~\autoref{cor:common-start} below we fix the radius $R_0$ for the rescaled variables, then choose $L$ and keep it fixed during projection. The projection neighborhood and the radius of reconstruction may depend on $L$.

\subsection{Uniform initial margins in spatial dimensions \texorpdfstring{$4\leq n\leq9$}{4 to 9}}
We write $Y=-G(\va,\vb)$, $\rho_0^2=-G(\va,\va)$ on the initial slice, and $c_n^2=-G((1,\ldots,n),(1,\ldots,n))$. Thus the direction $(1,\ldots,n)/c_n$ has Lorentzian square $-1$. In both constructions $d=\exp(-\sum_i\va^i)=\prod_i e^{-iL}$ and $\vbtot=\lambda/L$. We choose the initial value $t_0$ of billiard time using $c_n$. The inverse mean curvature $|\underline t|$ gives a separate scale on that slice, with no identification with elapsed proper time. More precisely, we have
\bel{eq:joint-kasner-time}
 t_0=c_n^2L^2,\qquad |\underline t|=(\operatorname{tr}_g\vK)^{-1}=Ld/\lambda .
\ee
\begin{proposition}[Uniform initial bounds in an Iwasawa frame]\label{prop:balanced-initial}
Fix $s>1$, $4\leq n\leq9$, a Kasner vector $p$ with $p_1\ne p_2$, and the rates~\eqref{eq:single-ridge-law}--\eqref{eq:common-switching}. On a fixed compact coordinate ball one can choose a fixed Gevrey-$s$ frame $\ehat$ and $\lambda=\lambda(p)>0$ such that for every sufficiently large $L$ there are Gevrey-$s$ vacuum data with $\ve=\ehat$, $\va^i=iL$ and future timelike velocity satisfying, uniformly on the ball,
\bel{eq:balanced-initial}
 \rho_0^2=t_0,\qquad \vbtot=\lambda/L,\qquad Y=1/2+o(1),\qquad
 \vb/\vbtot=p+o(1),\qquad 0<c\leq C_A\leq C .
\ee
One has the initial Kasner condition~\eqref{eq:initial-kasner-cut}, the rolling margins~\eqref{eq:rolling-strengthened} with $\vartheta=1/2$, and the bound~\eqref{eq:unscaled-start} below at a common positive radius. On compact subsets of the Kasner sphere with $p_1\ne p_2$ one can take the bounds and radius independent of $L,p$, with uniform bounds also for one parameter derivative of the rescaled data in local Kasner coordinates.
\end{proposition}
\phantomsection\label{rates:use:20262}
\begin{proof}
\noindent{\bf 1.} \emph{The frame and the momentum constraint.}
Put $m=n-1$, $u=x^m$, $d_i=e^{-iL}$. Take $\ehat_i=\del_i$ for $i<n$ and $\ehat_n=\del_n+f(u)\del_1$, with $f$ analytic on a neighborhood of the ball and $0<c_*\leq f'\leq C_*$. The choice $f(u)=u$ suffices in~\autoref{cor:common-start} below. We prescribe $g$ by~\eqref{gK-expr} with $\ve=\ehat$, which gives the Iwasawa frame by~\autoref{def:Iwasawa}. Since the only bracket is $[\ve_m,\ve_n]=f'\ve_1$ up to antisymmetry, only $\vT^1{}_{mn}=f'$ and its negative occur. We prescribe constant $\vS_i{}^{i+1}=s_i>0$ and set all other shears equal to zero.

In the orthonormal frame $E_i=d_i^{-1}\ve_i$ we have $[E_m,E_n]=cE_1$, with $c=d_1f'/(d_m d_n)$. Writing $\nabla_j=\nabla_{E_j}$, we obtain from the Koszul formula
\bse
\be
 \nabla_m E_n=-\nabla_n E_m=cE_1/2,\quad
 \nabla_1 E_m=\nabla_m E_1=-cE_n/2,\quad
 \nabla_1 E_n=\nabla_n E_1=cE_m/2 .
\ee
All other derivatives vanish. The sectional curvatures of the $(m,n)$, $(1,m)$ and $(1,n)$ planes are $-3c^2/4,c^2/4,c^2/4$, respectively. Derivatives of $c$ are orthogonal to the components contracted here and the remaining frame planes have zero curvature. Hence
\be
 \mathrm{Scal}_g=2\sum_{i<j}\mathrm{Sect}(E_i,E_j)=-c^2/2,\qquad
 d^2\mathrm{Scal}_g=-\frac12 e^{-2w_1\cdot\va}(f')^2 .
\ee
\ese
The matrix $d\vK(E_i,E_j)$ has diagonal $\vb$ and adjacent entries $e^{-L}s_i/2$. We let the diagonal depend only on $u$ with constant sum and constant $m$-th entry. The trace is constant and only $E_m$ differentiates functions of $u$, while every $d\vK(E_m,E_j)$ is constant. Thus the differentiated terms in the momentum constraint vanish. The connection terms are multiples of $\vK(E_1,E_m)$ and $\vK(E_1,E_n)$, both zero since $m\geq3$. For $m=2$ the first entry would instead be required to give a nonzero symmetry wall coefficient.

\vskip.2cm
\noindent{\bf 2.} \emph{Solving the scalar constraint.}
We take $\lambda=(2\sum_i i(1-p_i))^{-1}>0$ so that $-G(\va,\lambda p/L)=1/2$. With $\varepsilon_i$ the coordinate vectors we set
\bse
\be
 \vb=\frac{\lambda}{L}p+z(u)(\varepsilon_1-\varepsilon_2),\qquad
 H=\frac12\Bigl(e^{-2L}\sum_{i<n}s_i^2+e^{-2w_1\cdot\va}(f')^2\Bigr).
\ee
Both quantities required to be constant in the first step of the proof are unchanged. Multiplying the Hamiltonian constraint by $d^2$ and using $\sum p_i=\sum p_i^2=1$ gives, with $\Delta_p=\lambda(p_1-p_2)/L$,
\be
 -G(\vb,\vb)=H,\qquad z^2+\Delta_p z+H/2=0,\qquad
 z=-\frac{H}{\Delta_p(1+\sqrt{1-2H/\Delta_p^2})}.
\ee
\ese
We choose the small root, taking $\sqrt{1-2H/\Delta_p^2}=1$ at $H=0$. On a fixed complex neighborhood, $H=\Obig(e^{-2L})$ and $|\Delta_p|\gtrsim L^{-1}$, so $|2H/\Delta_p^2|<1/2$ for large $L$ and $z=\Obig(Le^{-2L})$. On the real slice $\vbtot>0$ and $-G(\vb,\vb)=H>0$, although $H$ is exponentially small.

\vskip.2cm
\noindent{\bf 3.} \emph{Uniform estimates and rolling margins.}
We obtain $Y=1/2+Lz$ and $\vb/\vbtot=p+\Obig(L^2e^{-2L})$. On a compact set of Kasner vectors away from $p_1=p_2$ we can use finitely many analytic charts, shrinking their complex neighborhoods so the lower bound on $|\Delta_p|$ persists. The bounds for $f'$ and $z$ on these neighborhoods give Cauchy estimates in $u$ and in the parameters. Only iterations of $\ehat_m$ act nontrivially on the varying scalar components and both frame change matrices are the identity. This gives a common Gevrey radius, also for the first parameter derivatives.

At $t_0=c_n^2L^2$ the fixed rates~\eqref{eq:single-ridge-law}--\eqref{eq:common-switching} give
\be
 \hcomp(t_0)=\Obig(L^{2/3})=o(L),\qquad
 \del_t\hcomp(t_0)=\Obig(L^{-4/3})=o(L^{-1}),\qquad
 \fsub(\vatot)=o(L).
\ee
Since $\vatot\asymp L$, $\vbtot=\lambda/L$ and every height is at least $L$, these estimates give the compression, initial Kasner and ridge inequalities. The coefficients $f'/2,s_i/2$ are uniformly positive. Thus $e^{-\hstop(t_0)}=(1+\log(2+t_0))^{-1}\to0$ gives $|C_A|/2\geq e^{-\hstop(t_0)}$ for every wall, as required in the second alternative of~\eqref{eq:rolling-strengthened}.
\end{proof}

\section{Gaussian measures on Gevrey spaces}

\label{sec:distrib}

\subsection{Spectral spaces on the reference manifold}
\label{subsec:spectral-spaces}

\paragraph{Reference manifold and observer domains.}

We sample two independent symmetric tensors before imposing the constraints. The almost-sure bounds of~\autoref{prop:gaussian-sharp-regularity} below give the available radii. For conditioning we use positive probability of balls in the same spectral topology, by~\autoref{prop:truncation-proba} and~\autoref{prop:open-pairs} below. We then restrict to the common spatial domain, project in~\autoref{sec:projection} below and vary the initial direction in~\autoref{sec:initial-rolling-probability} below.

For the probabilistic construction we assume that the spatial manifold $\Mcal$ of~\autoref{sec:stable} is embedded as a domain of the same dimension in a compact manifold $\widehat{\Mcal}$ without boundary. When $\Mcal$ is closed, we may take $\widehat{\Mcal}=\Mcal$. We fix a smooth Riemannian metric $\gref$ on $\widehat{\Mcal}$. For sampling, $\gref$ defines the Bochner Laplacian and the metric mean. The second mean $\vKref\in L^2(\gref)$ must have the regularity required of the sample. Neither mean need satisfy the constraints. We fix the evolution frame $\ehat$ only on a neighborhood of the observer balls in $\Mcal$. These balls are defined by $g_{\ehat}$ and their closures lie in the interior of $\Mcal$ as in~\autoref{subsec:geometry-rolling-balls}.

In~\autoref{thm:projection-random-Gevrey} below, we restrict fluctuations sampled on $\widehat{\Mcal}$ to a domain $D$ containing the observer balls and add them to a vacuum pair on $D$, without requiring a global vacuum extension. Alternatively, we project on $\widehat{\Mcal}$ before restricting. The laws may differ; neither prescription fixes the physical boundary values.

\paragraph{The Bochner Laplacian and Weyl asymptotics.}

On the closed reference manifold $(\widehat{\Mcal},\gref)$, we define the Bochner Laplacian on symmetric covariant two-tensors by
\be
\DeltaB^{\gref} A_{ab} \coloneqq \nabla_c \nabla^c A_{ab}
\ee
where $\nabla$ is the Levi--Civita connection of~$\gref$ and $a,b,c$ are abstract Penrose indices.
We write $L_{\mathrm B}$ for the nonnegative self-adjoint realization of $- \DeltaB^{\gref}$ in $L^2(\widehat{\Mcal};\operatorname{Sym}^2T^*\widehat{\Mcal})$, equipped with the inner product determined by $\gref$ and $d\vol_{\gref}$. Its symmetric bilinear form on $H^1(\widehat{\Mcal};\operatorname{Sym}^2T^*\widehat{\Mcal})$ is
\bel{equa-realiserDelta}
(A,B)\longmapsto \int_{\widehat{\Mcal}} \langle\nabla A,\nabla B\rangle_{\gref} \,d\vol_{\gref}.
\ee
By elliptic regularity and compactness of the embedding of $H^1$ into $L^2$, the operator $L_{\mathrm B}$ has compact resolvent and smooth eigentensors. We choose a complete orthonormal basis of real eigentensors satisfying
\bel{equa-spectre}
L_{\mathrm B}=- \DeltaB^{\gref}, \qquad
L_{\mathrm B}A^{(k)} = \lambda_{(k)}A^{(k)}, \qquad
0\leq \lambda_{(1)} \leq \lambda_{(2)} \leq \dots.
\ee
The eigenvalues are counted with multiplicity, and the eigentensors satisfy the orthonormality relations
\be
\int_{\widehat{\Mcal}} A_{ij}^{(k)} A_{i'j'}^{(k')} \gref^{ii'} \gref^{jj'} \, d\vol_{\gref} = \delta_{kk'} .
\ee
In order to determine the decay required of the spectral coefficients, we first recall the growth of the eigenvalues.

\begin{proposition}[Weyl asymptotics for the Bochner Laplacian on symmetric tensors]\label{prop:Weyl-asymptotics}
Let
\be
N(\lambda) \coloneqq \#\bigl\{k\geq1:\lambda_{(k)} \leq \lambda\bigr\}
\ee
be the eigenvalue counting function of the nonnegative Bochner Laplacian on symmetric two-tensors, with eigenvalues counted with multiplicity. Then, as $\lambda\to+ \infty$, one has
\be
N(\lambda) \sim \kappa_n\,\lambda^{n/2} \Vol_{\gref}(\widehat{\Mcal}),
\qquad
\kappa_n\coloneqq
\frac{n(n+1)}{2(4\pi)^{n/2} \Gamma(n/2 +1)}.
\ee
Here $n(n+1)/2$ is the rank of the symmetric two-tensor bundle. In particular, one has
\be
1+ \lambda_{(k)} \asymp k^{2/n}
\qquad\text{for all $k\geq1$}.
\ee
\end{proposition}

\begin{proof}
The principal symbol of $L_{\mathrm B}$ at a covector $\xi$ is $|\xi|_{\gref}^2$ times the identity on the space of symmetric covariant two-tensors. The Weyl law for a Laplace-type operator therefore gives the coefficient $\kappa_n$, since the Euclidean unit ball has volume $\pi^{n/2}/\Gamma(n/2+1)$ and the rank of the bundle is $n(n+1)/2$. The resulting asymptotics of the counting function give $\lambda_{(k)} \asymp k^{2/n}$ for large $k$. The addition of $1$ makes the comparison valid for all $k\geq1$, including the eigentensors in the kernel of $L_{\mathrm B}$.
\end{proof}

\paragraph{Spectral Sobolev and Gevrey spaces.}

We now define the Sobolev and Gevrey spaces in terms of the eigenvalues and eigentensors of $L_{\mathrm B}$. For $m\in\RR$ and $s,\rho>0$, we set
\bel{eq:spectral-tensor-norms}
\|X\|_{H_{L_{\mathrm B}}^m}^2 \coloneqq\sum_{k\geq1}(1+ \lambda_{(k)})^m|x_{(k)}|^2,
\qquad
\|X\|_{\Gcal_{s,\rho}(L_{\mathrm B})}^2 \coloneqq\sum_{k\geq1}e^{2 \rho\lambda_{(k)}^{1/(2s)}}|x_{(k)}|^2.
\ee
Here $x_{(k)} \coloneqq\langle X,A^{(k)} \rangle_{L^2(\gref)}$ for $X\in L^2$. The spectral Hilbert spaces $H_{L_{\mathrm B}}^m$ and $\Gcal_{s,\rho}(L_{\mathrm B})$ are defined by completion of the finite sums of eigentensors in these norms. In particular, $H_{L_{\mathrm B}}^0=L^2$, while $H_{L_{\mathrm B}}^m$ for $m<0$ includes distribution-valued tensor fields. By elliptic regularity for $1+L_{\mathrm B}$, $H_{L_{\mathrm B}}^m$ agrees with the ordinary Sobolev space $H^m$, with equivalent norms. On a fixed domain, for nonnegative integer $m$, the corresponding local Sobolev norms also agree, up to multiplicative constants, with the ordered frame norms of~\autoref{sec:Sobolev}, whenever a smooth spanning frame is fixed. These equivalences do not give time-uniform estimates on the decreasing spatial domains of a pointed development. A tensor is of spectral Gevrey class $s$ if it belongs to $\Gcal_{s,\rho}(L_{\mathrm B})$ for some $\rho>0$. We distinguish the \emph{spectral radius} $\rho$ from the \emph{coordinate Gevrey radius} $r$ in the Gevrey spaces $\mathcal D_{s,r}(D)$ defined by coordinate derivatives in~\eqref{eq:projection-Gnorm}. These two parameters are independent of the spatial radius of a ball in~\autoref{sec:Sobolev}.

\paragraph{Bounds for eigentensors and spectral expansions.}

We next relate the growth of the eigenvalues to the norms of the eigentensors and to the decay of the coefficients in a spectral expansion.

\Needspace{4\baselineskip}
\begin{proposition}[Norms of the eigentensors of the Bochner Laplacian]\label{prop:norms-Ak}
For every fixed integer $m\geq0$, there is $C_m$ such that each eigentensor in \eqref{equa-spectre} satisfies
\be
\|A^{(k)} \|_{H^m} \leq C_m(1+ \lambda_{(k)})^{m/2}.
\ee
For $m>n/2$, standard Sobolev embedding gives
\be
\|A^{(k)} \|_{L^\infty} \leq C_m(1+ \lambda_{(k)})^{m/2}.
\ee
For a smooth reference metric the constants may depend on the metric and on $m$. In the spectral Gevrey norm, for each $s,\rho>0$, one has
\be
\|A^{(k)} \|_{\Gcal_{s,\rho}(L_{\mathrm B})} =e^{\rho\lambda_{(k)}^{1/(2s)}}.
\ee
\end{proposition}

\begin{proof}
The first bound follows from the equivalence of the Sobolev norms, since $\|A^{(k)} \|_{H_{L_{\mathrm B}}^m}=(1+ \lambda_{(k)})^{m/2}$. The second follows by the Sobolev embedding for $m>n/2$. The Gevrey norm follows directly from the normalization of $A^{(k)}$ in $L^2$.
\end{proof}

\begin{proposition}[Spectral characterization of Sobolev and Gevrey spaces]\label{prop:norm-X}

Consider a spectral expansion $X=\sum_{k\geq1}x_{(k)}A^{(k)}$ in the norms~\eqref{eq:spectral-tensor-norms}.
\bei
\item For $m\in\RR$, convergence in $H_{L_{\mathrm B}}^m$ is equivalent to
\be
\sum_{k\geq1}(1+ \lambda_{(k)})^m|x_{(k)}|^2 < + \infty.
\ee
Thus $|x_{(k)}|\leq Ck^{-\beta}$ implies $X\in H_{L_{\mathrm B}}^m$ whenever $\beta>m/n+1/2$. If $\limsup_{k\to+ \infty} k^{m/n}|x_{(k)}|>0$, then $X\notin H_{L_{\mathrm B}}^m$.
\item For $s,\rho>0$, convergence in $\Gcal_{s,\rho}(L_{\mathrm B})$ is equivalent to the finiteness of the exponentially weighted square sum defining its norm. Given $\eta>0$ and $\beta_1\in\RR$, the bound
\be
|x_{(k)}|\leq Ce^{- \eta\lambda_{(k)}^{1/(2s)}}(1+ \lambda_{(k)})^{-\beta_1}
\ee
gives convergence for $0<\rho<\eta$, and also for $\rho=\eta$ if $\beta_1>n/4$. If $\limsup_{k\to+ \infty} e^{\rho\lambda_{(k)}^{1/(2s)}}|x_{(k)}|>0$, the Gevrey norm is infinite.
\eei
\end{proposition}

\begin{proof}
The two series criteria follow from the definitions of the spectral norms. By Weyl's estimate, the Sobolev series is bounded by a constant times $\sum_{k\geq1}k^{2m/n-2 \beta}$. In the Gevrey series the exponential factor $e^{-2(\eta-\rho)\lambda_{(k)}^{1/(2s)}}$ dominates every power of $k$ when $\rho<\eta$. At $\rho= \eta$, the series is bounded by a constant times $\sum_{k\geq1} k^{-4\beta_1/n}$, which converges for $\beta_1>n/4$. The two sufficient criteria for divergence follow from the necessary vanishing of the summands. Neither criterion is necessary.
\end{proof}

\paragraph{Comparison with coordinate Gevrey spaces.}

To compare the spectral and coordinate Gevrey norms we assume that $s>1$ and that $\widehat{\Mcal}$ and $\gref$ are of Gevrey class $s$.\footnote{A smooth reference metric suffices for the spectral probability laws below.} In Appendix~\ref{app:projection-derivative-to-spectral}, Propositions~\ref{prop:projection-gevrey-metric} and~\ref{prop:projection-derivative-to-spectral} below give the two continuous embeddings with a possible change of radius. For every spectral radius $\rho>0$ we can choose a coordinate Gevrey radius $r>0$ such that
\be
\|X\|_{s,r;\widehat{\Mcal}} \leq C\|X\|_{\Gcal_{s,\rho}(L_{\mathrm B})},
\ee
and for every coordinate Gevrey radius $r>0$ we can choose a spectral radius $\rho>0$ such that
\be
\|X\|_{\Gcal_{s,\rho}(L_{\mathrm B})} \leq C\|X\|_{s,r;\widehat{\Mcal}}.
\ee
The constant in each estimate is independent of the tensor $X$. Taking the union over all positive radii on the closed reference manifold, we obtain
\be
\bigcup_{\rho>0} \Gcal_{s,\rho}(L_{\mathrm B})= \bigcup_{r>0} \mathcal D_{s,r}(\widehat{\Mcal}).
\ee
The radii in the two estimates may differ. On a compact Gevrey-$s$ subdomain with a fixed Gevrey-$s$ frame, the componentwise norms $G^2_{s,R}$ and $G^\infty_{s,R}$ of~\autoref{subsec:Gevrey} likewise define the same Gevrey class as the coordinate norms when the radius is allowed to vary.
The first estimate also applies after restriction to a compact Gevrey-$s$ subdomain, with constants adapted to that domain. This is the comparison needed in~\autoref{thm:projection-random-Gevrey} below. In the opposite direction, for a tensor defined only on a subdomain, an extension to the ambient closed manifold is needed before defining its ambient spectral norm.

\subsection{Gaussian laws and almost-sure regularity}

\paragraph{The reference space and the Gaussian law.}
We construct probability measures on the real Hilbert space $L^2(\gref)$ of symmetric covariant two-tensors on $\widehat{\Mcal}$ introduced in \autoref{subsec:spectral-spaces}. To construct a random tensor in this space, we first choose a deterministic tensor $Z\in L^2(\gref)$ with spectral coefficients $z_{(k)}= \langle Z,A^{(k)} \rangle_{L^2(\gref)}$, and a sequence of positive numbers $\sigma_{(k)}$ satisfying $\sum_{k\geq1} \sigma_{(k)}^2<+ \infty$. The coefficients $\sigma_{(k)}$ prescribe the size of the fluctuations around $Z$ in the different spectral modes.

Let $(\xi_k)_{k\geq1}$ be independent standard real Gaussian random variables\footnote{A standard real Gaussian random variable has probability density $(2 \pi)^{-1/2}e^{-x^2/2}$ on $\RR$, mean zero, and variance one. Independence means that the joint law of any finite collection of these variables is the product of their individual laws.}. More explicitly, on the space $\Omega\coloneqq\RR^{\NN}$ of real sequences, take the product probability measure $\Pbb_0$ of the standard one-dimensional Gaussian measures and set $\xi_k(\omega)\coloneqq\omega_k$ for $\omega\in\Omega$. We denote expectation with respect to $\Pbb_0$ by $\Ebb_0$. We set
\be
X\mathrel{\coloneqq}Z+ \sum_{k\geq1} \sigma_{(k)} \xi_k A^{(k)}.
\ee
To prove convergence in $L^2(\gref)$ we use orthonormality and monotone convergence to obtain
\be
\Ebb_0\Bigl( \sum_{k\geq1} \sigma_{(k)}^2 \xi_k^2 \Bigr)
= \sum_{k\geq1} \sigma_{(k)}^2<+ \infty.
\ee
Thus the series of squared coefficients is finite with probability one, and the series defining $X$ converges in $L^2(\gref)$ with probability one. It also converges in mean square, since the expected squared norm of its tail is $\sum_{k>j} \sigma_{(k)}^2 \to0$ as $j\to+ \infty$. We set $X=Z$ on the exceptional set of probability zero on which the series does not converge. The set of convergence is measurable by the Cauchy criterion, and the limit of the measurable partial sums defines a measurable map from $\Omega$ into $L^2(\gref)$.

On tensor space we use the image measure $\mu=X_*\Pbb_0$.\footnote{The Borel sets of a Hilbert space form the $\sigma$-algebra generated by its open sets.} For a Borel set $B$ and an integrable function $F$ we have
\be
\mu(B)=\Pbb_0\bigl(X^{-1}(B)\bigr),\qquad \Ebb_\mu F=\int F\,d\mu=\Ebb_0(F\circ X).
\ee
We write $\mu(E\mid B)$ for the conditional probability of $E$ when $\mu(B)>0$.

The law is Gaussian since for every deterministic test tensor $A\in L^2(\gref)$ the scalar $\langle X,A\rangle_{L^2(\gref)}$ has a real Gaussian distribution. Indeed, the corresponding scalar partial sums are sums of independent Gaussian variables and converge in mean square. Their means converge to $\langle Z,A\rangle_{L^2(\gref)}$ and their variances converge to $\sum_k\sigma_{(k)}^2|\langle A,A^{(k)} \rangle_{L^2(\gref)}|^2$. The mean tensor of the law is $Z$. The spectral coefficients of $X$ satisfy
\be
x_{(k)}=z_{(k)}+\sigma_{(k)}\xi_k\qquad\text{almost surely}.
\ee
They are independent real Gaussian variables with mean $z_{(k)}$ and variance $\sigma_{(k)}^2$.

\paragraph{The covariance operator.}

For deterministic test tensors $A,B\in L^2(\gref)$ we define the covariance operator $\Ccal$ by
\be
\langle\Ccal A,B\rangle_{L^2(\gref)} \coloneqq
\Ebb_0\bigl(\langle X-Z,A\rangle_{L^2(\gref)} \langle X-Z,B\rangle_{L^2(\gref)}\bigr).
\ee
The right-hand side is bounded in absolute value by $\|A\|_{L^2(\gref)} \|B\|_{L^2(\gref)} \Ebb_0(\|X-Z\|_{L^2(\gref)}^2)$, so it defines a unique bounded operator. In particular, $\langle\Ccal A,A\rangle_{L^2(\gref)}$ is the variance of the scalar $\langle X,A\rangle_{L^2(\gref)}$. Since the spectral coefficients are independent, their centered products have expectation $\Ebb_0(\sigma_{(k)} \xi_k\,\sigma_{(j)} \xi_j)= \sigma_{(k)}^2 \delta_{kj}$. Consequently, in the basis of eigentensors of $L_{\mathrm B}$ we obtain
\be
\Ccal A^{(k)}= \sigma_{(k)}^2 A^{(k)},\qquad k\geq1.
\ee
It is a nonnegative self-adjoint operator with finite trace $\sum_k\sigma_{(k)}^2$. Thus specifying its eigenvalues $\sigma_{(k)}^2$ specifies the variances, and taking their positive square roots gives the coefficients $\sigma_{(k)}$ in the random series. We now choose these eigenvalues as functions of the Bochner Laplacian. For a function $f$ on its spectrum, the notation $f(L_{\mathrm B})$ means that $f(L_{\mathrm B})A^{(k)}=f(\lambda_{(k)})A^{(k)}$.

\paragraph{Sobolev and Gevrey reference measures.}

We make two choices of the covariance operator, corresponding to polynomial and exponential decay of its eigenvalues, respectively.

\begin{definition}
Let $Z$ be as above.
\bei
\item For $N>0$, the \niceword{Sobolev reference measure} $\Ncal_{\gref}(Z;N)$ is the Gaussian law with mean $Z$ and covariance operator $\Ccal^N$ defined by
\bel{equa-Gauss-Sobolev}
\Ccal^N\mathrel{\coloneqq}(1+L_{\mathrm B})^{-N-n/2},
\qquad
\sigma_{(k)}^2=(1+ \lambda_{(k)})^{-N-n/2}.
\ee
\item For $s>0$ and covariance parameter $R_{\mathrm{cov}}>0$, the \niceword{Gevrey reference measure} $\Ncal_{\gref}(Z;s,R_{\mathrm{cov}})$ has mean $Z$ and covariance operator $\Ccal^{s,R_{\mathrm{cov}}}$ defined by
\bel{equa-Gauss-Gevrey}
\Ccal^{s,R_{\mathrm{cov}}} \mathrel{\coloneqq} \exp\bigl(-(R_{\mathrm{cov}}^2L_{\mathrm B})^{1/(2s)} \bigr),
\qquad
\sigma_{(k)}^2= \exp\bigl(-(R_{\mathrm{cov}}^2 \lambda_{(k)})^{1/(2s)} \bigr).
\ee
\eei
\end{definition}

The superscripts $N$ and $(s,R_{\mathrm{cov}})$ specify the covariance parameters. In both cases the variances are summable, by Proposition~\ref{prop:Weyl-asymptotics}, and the construction of the measures above applies. In the Sobolev case, Weyl's estimate gives $\sigma_{(k)}^2 \asymp k^{-1-2N/n}$. The additional exponent $n/2$ in~\eqref{equa-Gauss-Sobolev} accounts for the growth in the number of eigenvalues and makes $N$ the critical Sobolev order, as we prove next. In the Gevrey case, we set $\kappa\coloneqq R_{\mathrm{cov}}^{1/s}$, so that
\be
\sigma_{(k)}^2=e^{-\kappa\lambda_{(k)}^{1/(2s)}},
\qquad\sigma_{(k)}=e^{-(\kappa/2)\lambda_{(k)}^{1/(2s)}}.
\ee
Here $\kappa=R_{\mathrm{cov}}^{1/s}$ controls the decay of the variances, independently of the Weyl coefficient $\kappa_n$. The threshold for the spectral radius $\rho$ of the centered perturbation is $\kappa/2$.

\paragraph{Sharp thresholds of almost-sure regularity.}

We now determine the almost-sure regularity of $X-Z$ and of $X$. The thresholds concern the spectral norms~\eqref{eq:spectral-tensor-norms} of~\autoref{subsec:spectral-spaces}. When $\widehat{\Mcal}$ and $\gref$ are of Gevrey class $s>1$, the comparison in that subsection gives a positive coordinate Gevrey radius from a positive spectral radius.

\begin{proposition}[Sharp almost-sure regularity of the Gaussian perturbation]\label{prop:gaussian-sharp-regularity}
The centered random perturbation $X-Z$ has the following regularity for any mean $Z\in L^2(\gref)$.
\bei
\item For $N>0$ and the law $\Ncal_{\gref}(Z;N)$, the perturbation $X-Z$ almost surely belongs to $H_{L_{\mathrm B}}^{N-\eps}$ for every $\eps>0$, but not to $H_{L_{\mathrm B}}^N$. If $Z\in H_{L_{\mathrm B}}^N$, these conclusions hold for $X$ as well.
\item For $s,R_{\mathrm{cov}}>0$ and the law $\Ncal_{\gref}(Z;s,R_{\mathrm{cov}})$, the perturbation $X-Z$ almost surely belongs to $\Gcal_{s,\rho}(L_{\mathrm B})$ for every $0<\rho<\kappa/2$ but not for $\rho\geq\kappa/2$, and does not belong to any spectral Gevrey class of order $0<s'<s$ at a positive radius. If $Z\in\Gcal_{s,\kappa/2}(L_{\mathrm B})$, these conclusions hold for $X$ as well.
\eei
\end{proposition}

\begin{proof}
\noindent{\bf 1. \it Sobolev regularity.} For $\mu=\Ncal_{\gref}(Z;N)$ and $\eps>0$, the monotone convergence theorem and $\Ebb_0(\xi_k^2)=1$ give
\be
\Ebb_\mu\Bigl(\|X-Z\|_{H_{L_{\mathrm B}}^{N- \eps}}^2\Bigr) = \sum_k(1+ \lambda_{(k)})^{-n/2- \eps}<+ \infty.
\ee
The last series converges by Weyl's estimate, since its terms have order $k^{-1-2 \eps/n}$. A nonnegative random variable with finite expectation is finite with probability one, hence $X-Z\in H_{L_{\mathrm B}}^{N-\eps}$ almost surely. Taking the intersection of these probability-one events for $\eps=1/j$ ($j\geq1$) proves the simultaneous statement for all $\eps>0$.

At the critical order $N$, the squared norm equals $\sum_k a_k\xi_k^2$ with $a_k\coloneqq(1+ \lambda_{(k)})^{-n/2} \asymp k^{-1}$. Divergence of its expectation does not by itself imply divergence with probability one. To prove the latter, consider the partial sums $S_j\coloneqq\sum_{k=1}^{2^j}a_k\xi_k^2$. Their means are bounded below by $cj$ for some $c>0$, whereas, by independence and $\operatorname{Var}(\xi_k^2)= 2$, their variances are bounded by $2 \sum_k a_k^2<+ \infty$. Chebyshev's inequality gives $\Pbb_0(S_j<cj/2)\leq Cj^{-2}$. These probabilities are summable, so with probability one the inequality $S_j<cj/2$ occurs only finitely often\footnote{By the first Borel--Cantelli lemma, this follows because the probability that at least one of the events with index $j\geq J$ occurs is at most the sum of their probabilities, which tends to zero as $J\to+ \infty$.}. Thus $S_j\to+ \infty$ almost surely, and the full series $\sum_k a_k\xi_k^2$ diverges almost surely. If $Z\in H_{L_{\mathrm B}}^N$, addition of $Z$ cannot change membership in this linear space or in any of the larger spaces $H_{L_{\mathrm B}}^{N-\eps}$.

\vskip.2cm
\noindent{\bf 2. \it Gevrey regularity.} For $\mu=\Ncal_{\gref}(Z;s,R_{\mathrm{cov}})$, the expectation of the squared spectral norm is
\be
\Ebb_\mu\Bigl(\|X-Z\|_{\Gcal_{s,\rho}(L_{\mathrm B})}^2\Bigr) = \sum_k e^{-(\kappa-2 \rho) \lambda_{(k)}^{1/(2s)}}.
\ee
The series converges for $0<\rho<\kappa/2$. A countable sequence of radii increasing to $\kappa/2$ gives the simultaneous statement for all such $\rho$, by monotonicity of the norms. At $\rho= \kappa/2$ the squared norm is $\sum_k\xi_k^2$, which diverges almost surely. Indeed, by independence the probability that $|\xi_k|\leq1$ holds for every $k\geq j$ is zero for each $j$ (the infinite product of the same number strictly less than one vanishes). Thus $|\xi_k|>1$ occurs infinitely often with probability one. This proves non-membership at the critical radius and, by monotonicity, at every larger radius. For $0<s'<s$ and any $\rho'>0$, the weight $e^{2 \rho'\lambda_{(k)}^{1/(2s')}}$ dominates $e^{\kappa\lambda_{(k)}^{1/(2s)}}$ for all sufficiently large $k$. Consequently, $\Gcal_{s',\rho'}(L_{\mathrm B})\subseteq\Gcal_{s,\kappa/2}(L_{\mathrm B})$, and the critical-radius non-membership already excludes every smaller Gevrey order. Finally, if $Z\in\Gcal_{s,\kappa/2}(L_{\mathrm B})$, adding it preserves the lower-radius regularity and cannot remove the divergence at the critical radius. The same inclusion of spaces excludes smaller Gevrey orders for $X$.
\end{proof}

\subsection{Support, conditioning, and restriction}

\paragraph{Control of the Gaussian coefficients.}

We first determine the probability of imposing bounds on the spectral coefficients, before studying neighborhoods of tensors in a fixed Sobolev or Gevrey topology.

\begin{proposition}[Gaussian coefficient bounds with positive probability]
Let $X= \sum_k x_{(k)}A^{(k)}$ have the Sobolev or Gevrey reference law $\mu$ with covariance~\eqref{equa-Gauss-Sobolev} or~\eqref{equa-Gauss-Gevrey}, respectively.
\bei
\item For an interval $(a,b)\subset\RR$, one has
\be
\mu\bigl(x_{(k)} \in(a,b)\bigr) = \frac{1}{\sqrt{2 \pi\sigma_{(k)}^2}} \int_{a-z_{(k)}}^{b-z_{(k)}} \exp\Bigl(- \frac{x^2}{2 \sigma_{(k)}^2} \Bigr) \,dx.
\ee
\item For nonempty intervals $(a_{(k)},b_{(k)})\subset\RR$, one has
\be
\mu\bigl(x_{(k)}\in(a_{(k)},b_{(k)})\text{ for all }k\geq1\bigr)=\prod_{k\geq1}\mu\bigl(x_{(k)}\in(a_{(k)},b_{(k)})\bigr).
\ee
\item With positive probability, $|x_{(k)}-z_{(k)}|<2\sqrt{\log(1+k)}\,\sigma_{(k)}$ for every $k\geq1$. If $\sup_k|z_{(k)}|/\sigma_{(k)}<\infty$, the same conclusion holds with $|x_{(k)}|$ in place of $|x_{(k)}-z_{(k)}|$.
\eei
\end{proposition}

\begin{proof}
The first formula follows from the one-dimensional Gaussian density; independence and continuity from above give the infinite product. For the last conclusion take $M_0=0$ for the centered coefficients, or $M_0=\sup_k|z_{(k)}|/\sigma_{(k)}<\infty$ for the uncentered ones. If $p_k$ denotes the probability of violating the corresponding inequality, the Gaussian tail bound gives for large $k$
\be
p_k\leq 2 \exp\big(- \frac12(2 \sqrt{\log(1+k)}-M_0)^2 \big).
\ee
In particular, $p_k\lesssim k^{- \theta}$ for any fixed $1<\theta<2$. Since $p_k<1$ for every $k$ and $\sum_kp_k<+ \infty$, the probability is the product $\prod_k(1-p_k) = \exp(\sum_k\log(1-p_k))>0$.
\end{proof}

\paragraph{Support in the spectral spaces.}

We now establish that every open ball of the appropriate spectral Hilbert space has positive probability.

\Needspace{4\baselineskip}
\begin{proposition}[Positive probability of Sobolev and Gevrey balls]\label{prop:truncation-proba}
Let $\delta>0$.
\bei
\item For $N>0$, $0\leq m<N$ and $Z,\mathring X\in H_{L_{\mathrm B}}^m$, one sets $\mu=\Ncal_{\gref}(Z;N)$ and has
\be
\mu\Bigl(\|X- \mathring X\|_{H_{L_{\mathrm B}}^m}<\delta\Bigr)>0.
\ee
\item For $s,R_{\mathrm{cov}}>0$, $0<\rho<R_{\mathrm{cov}}^{1/s}/2$ and $Z,\mathring X\in\Gcal_{s,\rho}(L_{\mathrm B})$, one sets $\mu=\Ncal_{\gref}(Z;s,R_{\mathrm{cov}})$ and has
\be
\mu\Bigl(\|X- \mathring X\|_{\Gcal_{s,\rho}(L_{\mathrm B})}<\delta\Bigr)>0.
\ee
\item The Gevrey reference law also gives positive probability to every open ball of $H_{L_{\mathrm B}}^m$, for any $m\geq0$, provided that $Z\in H_{L_{\mathrm B}}^m$.
\eei
\end{proposition}

\begin{proof}
\bse
\noindent{\bf 1. \it Control of the high-frequency tail.}
Let $\mathcal H$ be a spectral Hilbert space in the statement, with squared norm $\sum_k h_k|x_{(k)}|^2$, and let $\mu$ denote the reference law. For the Sobolev law in the Sobolev space and the Gevrey law in the spectral Gevrey space, respectively, we have
\be
h_k\sigma_{(k)}^2=(1+ \lambda_{(k)})^{m-N-n/2}
\quad\text{or} \quad
h_k\sigma_{(k)}^2=e^{-(\kappa-2 \rho)\lambda_{(k)}^{1/(2s)}}.
\ee
Both series are summable by Weyl's estimate. For the Gevrey law in the Sobolev space $H_{L_{\mathrm B}}^m$, the weighted variances $(1+ \lambda_{(k)})^m e^{-\kappa\lambda_{(k)}^{1/(2s)}}$ are also summable. In each case the law on $\mathcal H$ is Gaussian, with covariance eigenvalues $h_k\sigma_{(k)}^2$ in the orthonormal basis $h_k^{-1/2}A^{(k)}$. This follows from the same random series construction in $\mathcal H$, since the sum of these variances is finite. Since $Z,\mathring X\in\mathcal H$, we deduce
\be
\Ebb_\mu\Bigl(\sum_{k>j}h_k|x_{(k)}- \mathring x_{(k)}|^2\Bigr)
= \sum_{k>j}h_k\bigl(\sigma_{(k)}^2 +|z_{(k)}- \mathring x_{(k)}|^2 \bigr)
\longrightarrow0.
\ee
For sufficiently large $j$, Markov's inequality gives a positive probability that this squared tail norm is less than $\delta^2/2$.
\ese
\vskip.2cm
\noindent{\bf 2. \it Control of the low frequencies.}
The joint density of the first $j$ Gaussian coefficients is strictly positive, so the event
\be
\sum_{k\leq j}h_k|x_{(k)}- \mathring x_{(k)}|^2<\delta^2/2
\ee
has positive probability. Independence of the two events gives the desired positive probability of $\|X- \mathring X\|_{\mathcal H}<\delta$.
\end{proof}

\paragraph{Conditioning on a neighborhood.}

We can condition the reference measure on any measurable event of positive probability. In particular, each spectral ball in the preceding proposition is Borel in the underlying $L^2$ space, since its squared distance to the center is the increasing limit of finite sums of squared weighted coefficients.

\begin{definition}
Under the assumptions of~\autoref{prop:truncation-proba}, the \niceword{conditioned Sobolev reference measure}, denoted by $\Ncal_{\gref}(Z,\mathring X,\delta;N,m)$, is defined as the reference measure $\Ncal_{\gref}(Z;N)$  (denoted by $\mu$ before conditioning) conditioned on the Sobolev ball
\be
B= \big\{X:\|X- \mathring X\|_{H_{L_{\mathrm B}}^m}<\delta\big\}.
\ee
Likewise, the \niceword{conditioned Gevrey reference measure}, denoted by $\Ncal_{\gref}(Z,\mathring X,\delta;s,R_{\mathrm{cov}},\rho)$, is defined as the reference measure $\mu= \Ncal_{\gref}(Z;s,R_{\mathrm{cov}})$ conditioned on the Gevrey ball
\be
B= \big\{X:\|X- \mathring X\|_{\Gcal_{s,\rho}(L_{\mathrm B})}<\delta\big\}.
\ee
Writing $\mu$ for the original reference law, the conditioned law is
\be
\mu_B(E)=\mu(E\mid B)= \frac{\mu(E\cap B)}{\mu(B)}.
\ee
\end{definition}

Under the conditioned law, $X$ belongs to $B$ almost surely. For $0<\delta<\infty$ this law is not Gaussian. Indeed, $x_{(1)}$ is bounded on $B$ and, by~\autoref{prop:truncation-proba}, takes values in two disjoint intervals with positive conditional probability. A nonconstant Gaussian variable has unbounded support.

\paragraph{Restriction to observer domains.}

For an arbitrary mean $Z\in L^2$, the centered law has full support in each admissible spectral Hilbert space $\mathcal H=H_{L_{\mathrm B}}^m$ ($0\leq m<N$) or $\mathcal H= \Gcal_{s,\rho}(L_{\mathrm B})$ ($0<\rho<\kappa/2$), respectively, and the law of $X$ has full support on $Z+ \mathcal H$ in the translated topology. Let $\Mcal_{t_0} \subset\widehat{\Mcal}$ be an initial observer ball with smooth boundary. The restriction
\be
H^m(\widehat{\Mcal})\longrightarrow H^m(\Mcal_{t_0})
\ee
is continuous and surjective. Thus for $Z\in H^m(\widehat{\Mcal})$ the restricted Sobolev law has full support in $H^m(\Mcal_{t_0})$ for $0\leq m<N$. In the Gevrey case suppose that restriction maps $\Gcal_{s,\rho}(L_{\mathrm B})$ continuously into the coordinate Gevrey space $\mathcal D_{s,r}(\Mcal_{t_0})$ for a fixed $r>0$. We take the closure of the restriction of $Z+\Gcal_{s,\rho}(L_{\mathrm B})$ in the affine space $Z|_{\Mcal_{t_0}}+\mathcal D_{s,r}(\Mcal_{t_0})$. This closure is precisely the support of the restricted law. Indeed, the restricted tensor belongs to it almost surely, and each open set meeting the closure meets the image itself. Its inverse image is therefore nonempty and open, hence has positive probability.

At a fixed coordinate Gevrey radius, this argument gives no surjectivity assertion. For the conditioning in~\autoref{thm:projection-random-Gevrey} below it suffices that the reference pair belong to the support.

\subsection{Random unconstrained data sets}

\paragraph{Positive definiteness of the metric.}
We first show that the sampled tensor $g$ is positive definite with positive probability.

\begin{proposition}[Positive probability of Riemannian metrics]\label{prop:positive-definite-gaussian-metrics}
For either of the following laws the random tensor $g$ is positive definite with positive probability.
\bei
\item For $\Ncal_{\gref}(\gref;N)$ with $N>n/2$, almost surely $g\in H_{L_{\mathrm B}}^{N-\eps}$ for every $\eps>0$ and $g\notin H_{L_{\mathrm B}}^N$.
\item For $\Ncal_{\gref}(\gref;s,R_{\mathrm{cov}})$ with $s,R_{\mathrm{cov}}>0$, almost surely $g\in\Gcal_{s,\rho}(L_{\mathrm B})$ for every $0<\rho<R_{\mathrm{cov}}^{1/s}/2$ and $g\notin\Gcal_{s,\rho}(L_{\mathrm B})$ for every $\rho\geq R_{\mathrm{cov}}^{1/s}/2$.
\eei
\end{proposition}

\begin{proof}
Since $L_{\mathrm B}\gref=0$, the mean belongs to every spectral Sobolev and Gevrey space, so~\autoref{prop:gaussian-sharp-regularity} applies to $g$. For the Sobolev law we choose $n/2<m<N$ and for the Gevrey law any $m>n/2$. By Sobolev embedding and compactness of $\widehat{\Mcal}$, a sufficiently small ball about $\gref$ in $H_{L_{\mathrm B}}^m$ consists of positive-definite metrics. In both cases this ball has positive probability by~\autoref{prop:truncation-proba}.
\end{proof}

We use independent copies of the centered perturbation for the two tensors $g$ and $\vK$.

\begin{definition}
A \niceword{random pair of symmetric tensors} is a pair $(g,\vK)$ distributed according to one of the probability measures
\be
\aligned
\pibf_{\gref,\vKref}(N)& \coloneqq\Ncal_{\gref}(\gref;N) \times\Ncal_{\gref}(\vKref;N)
&& \text{Sobolev setup,}
\\
\pibf_{\gref,\vKref}(s,R_{\mathrm{cov}})& \coloneqq\Ncal_{\gref}(\gref;s,R_{\mathrm{cov}}) \times\Ncal_{\gref}(\vKref;s,R_{\mathrm{cov}})
&& \text{Gevrey setup.}
\endaligned
\ee
An \niceword{unconstrained data set} is a pair $(g,\vK)$ of symmetric covariant two-tensors with $g$ positive definite. When the metric is sampled in a space continuously embedded in $C^0$, one obtains the law of a random data set by conditioning the product measure on this open event, which has positive probability by \autoref{prop:positive-definite-gaussian-metrics}.
\end{definition}

The vacuum constraints are imposed in~\autoref{sec:projection}. If the mean is not in the chosen spectral space, the centered perturbation still belongs to that space almost surely, while the sampled tensor belongs to its affine translate by the mean. Passing to an ordinary Sobolev or coordinate Gevrey topology requires the corresponding continuous comparison.

\paragraph{Open conditions on data sets.}

We apply the support property before projection. In a fixed-radius coordinate Gevrey space, a local open set must meet the support of the restricted global law.

\begin{proposition}[Positive probability of open sets of tensor pairs]\label{prop:open-pairs}
Let $\pibf_{\gref,\vKref}$ denote either $\pibf_{\gref,\vKref}(N)$ with $\mathcal H=H_{L_{\mathrm B}}^m$ and $0\leq m<N$, or $\pibf_{\gref,\vKref}(s,R_{\mathrm{cov}})$ with $\mathcal H=\Gcal_{s,\rho}(L_{\mathrm B})$ for $s,R_{\mathrm{cov}}>0$ and $0<\rho<R_{\mathrm{cov}}^{1/s}/2$. In either case assume $(\gref,\vKref)\in\mathcal H\times\mathcal H$.
\bei
\item The product law has full support in the sense that
\be
\mathcal U\subset\mathcal H\times\mathcal H,\quad
\mathcal U\ne\emptyset,\quad \mathcal U\text{ open}
\qquad\Longrightarrow\qquad
\pibf_{\gref,\vKref}(\mathcal U)>0.
\ee
\item Fix an initial observer ball $\Mcal_{t_0}$, a frame $\ehat$ on a neighborhood of its closure, an order $\Klow\geq1$ and the initial rolling parameters. Let $\mathcal U_{\ehat}$ consist of the global pairs whose restrictions to the closed ball have positive-definite metric and satisfy the rolling inequalities of~\autoref{def:pointwise-rolling-regime} through order $\Klow$ with strict uniform margins, including $w_A\cdot\va>0$ for every wall. Assume that restriction to the ball is continuous into the required uniform norms and that the map to the \STabLe\ variables, including the algebraic lapse, is continuous there on the set of positive-definite metrics. Then
\be
\mathcal U_{\ehat} \ne\emptyset
\qquad\Longrightarrow\qquad
\pibf_{\gref,\vKref}(\mathcal U_{\ehat})>0.
\ee
\eei
\end{proposition}

\begin{proof}
Choose $(g_0,\vK_0)\in\mathcal U$. Since $\mathcal U$ is open, we can choose $\delta>0$ such that $B_{\mathcal H}(g_0,\delta)\times B_{\mathcal H}(\vK_0,\delta)\subset\mathcal U$. Each ball has positive probability by~\autoref{prop:truncation-proba}, so independence gives
\be
\pibf_{\gref,\vKref}(\mathcal U)
\geq
\pibf_{\gref,\vKref} \bigl(B_{\mathcal H}(g_0,\delta)\times B_{\mathcal H}(\vK_0,\delta)\bigr)>0.
\ee
The strict margins and the assumed continuity make $\mathcal U_{\ehat}$ open, so the second assertion follows. For a continuous restriction $T$ and a local open set $O$, we have $(T_*\pibf_{\gref,\vKref})(O)=\pibf_{\gref,\vKref}(T^{-1}O)$. The right-hand side is positive precisely when $T^{-1}O$ is nonempty, or equivalently when $O$ meets the closure of the image of the global space. On a smooth ball, Sobolev restriction is onto. Thus for strict finite-order rolling conditions open in $H^m\times H^m$, nonemptiness suffices whenever both means belong to $H^m$ and $m$ is sufficiently large, with $m<N$ for the Sobolev law. This also applies to the Gevrey law in the Sobolev topology by~\autoref{prop:truncation-proba}. An extension with a change of radius does not give surjectivity at a prescribed Gevrey radius.
\end{proof}

\section{Projection onto the Einstein constraint set}
\label{sec:projection}
We construct probability measures on vacuum initial data by correcting the Gaussian seeds of~\autoref{sec:distrib} while preserving their Gevrey regularity. On a domain with free boundary values we solve an elliptic equation using the adjoint of the linearized constraints. On a closed manifold Killing initial data give rise to a finite-dimensional obstruction. We separate these directions from the other equations and quantify the size of the projection neighborhoods near a Kasner torus.

\subsection{Local projection in Sobolev spaces}

\paragraph{Projection domains.}
The deformation method of Corvino and Schoen~\cite{Corvino,CorvinoSchoen} and our seed-to-solution formulation~\cite{LeFlochLeFloch-localization,LeFlochLeFloch-shielding} lead us to seek the correction in the range of a fixed adjoint of the linearized constraints.

The Gaussian perturbations are sampled on a compact reference manifold $\widehat{\Mcal}$ without boundary. We distinguish two choices of the projection domain $D$.
\bei
\item For a family of observers, we may restrict the sampled tensors to a fixed connected compact spatial domain $D$ with smooth boundary containing the initial observer balls of interest. For a single observer, $D$ may be the closure of its initial ball. We impose no boundary values on the physical tensors. The homogeneous conditions imposed below concern only the auxiliary fields in the adjoint construction.
\item We may instead project on $D= \widehat{\Mcal}$ and then restrict exact solutions to the initial observer domains. On a closed manifold, this construction requires the absence of Killing initial data at the projection center, or a separate resolution of the finite-dimensional obstruction (cf.~\autoref{subsec:projection-closed} below).
\eei
For~\autoref{cor:common-start} below we fix $D$ independently of the observer and use~\autoref{thm:projection-Gevrey-boundary} below, which permits a symmetric center. Its differentiability into Sobolev spaces is used in~\autoref{subsec:angular-rank}.

\paragraph{The constraint operator and its domain.}

We denote by $q=(g,\vK)$ a pair consisting of a Riemannian metric and a symmetric two-tensor. We use $\del_t g=-2\vL\vK$ as in~\eqref{Einstein-evol-ADM} and write $g>0$ for positive definiteness. The Hamiltonian and momentum constraint operators, in ADM notation, are given by
\bel{eq:projection-ADM-constraints}
\aligned
\Phi(q)& \coloneqq(\mathscr H_{\rm ADM}(g,\vK),\mathscr J_{\rm ADM}(g,\vK)),\\
\mathscr H_{\rm ADM}(g,\vK)& \coloneqq R_g-|\vK|_g^2 +(\operatorname{tr}_g\vK)^2,\\
\mathscr J_{\rm ADM}(g,\vK)& \coloneqq \operatorname{div}_g\vK-d\operatorname{tr}_g\vK.
\endaligned
\ee
The vanishing of these operators is equivalent to the vanishing of the corresponding operators in the \STabLe\ formulation. We use the ADM expressions in order to construct initial data before choosing the moving frame.

In spatial dimension $n\geq3$, fix an integer $m>n/2+2$. Using fixed smooth reference norms we introduce the Sobolev spaces
\bel{equa-troisespaces}
\aligned
\mathcal X^m& \coloneqq H^m(D;\operatorname{Sym}^2T^*D) \times H^m(D;\operatorname{Sym}^2T^*D),\\
\mathcal Y^m& \coloneqq H^{m-2}(D) \times H^{m-1}(D;T^*D),\\
\mathcal V^m& \coloneqq H^{m+2}(D) \times H^{m+1}(D;TD).
\endaligned
\ee
The physical tensors in $\mathcal X^m$ have free boundary values. We fix a smooth projection center $q_{\rm proj}=(g_{\rm proj},\vK_{\rm proj})$ on $D$. We may take the restriction of the Gaussian mean $(\gref,\vKref)$ if it is smooth on $D$ and satisfies the required constraints there. Alternatively, we may add the restricted centered perturbations to a pair chosen directly on $D$. For the vacuum projection we require
\be
\Phi(q_{\rm proj}) =0.
\ee
On the open set of pairs with positive-definite metric in $\mathcal X^m$, the map $\Phi$ into $\mathcal Y^m$ is real analytic. This follows from the Sobolev multiplication estimates, the analyticity of inversion on positive-definite matrices, and the coordinate expressions of~\eqref{eq:projection-ADM-constraints}. The Hamiltonian residual involves second derivatives of the metric, while the momentum residual involves first derivatives of both tensors.

\paragraph{A right inverse of the linearized constraints.}

Let $P\coloneqq D\Phi(q_{\rm proj})$ be the linearized constraint operator and $P^*$ its formal $L^2(g_{\rm proj})$ adjoint, acting on pairs $(u,V)$ consisting of a function and a vector field. In the source space $\mathcal Y^m$, one-forms are identified with vector fields by means of $g_{\rm proj}$ when forming $L^2(g_{\rm proj})$ scalar products. Thus $P^*$ takes values in pairs of symmetric two-tensors. Both inner products use the volume form $d\vol_{g_{\rm proj}}$. We introduce the (unweighted) \niceword{quadratic adjoint functional}
\bel{eq:projection-quadratic}
(u,V)\longmapsto\frac12 \int_D |P^*(u,V)|_{g_{\rm proj}}^2 \,d\vol_{g_{\rm proj}}.
\ee
Chru\'sciel and Delay~\cite{ChruscielDelay} study surjectivity of the constraint map in weighted Sobolev spaces. Here we use the unweighted functional with equal weights for the two tensor components. Other fixed smooth positive weights are possible. When the boundary is nonempty we impose
\bel{eq:projection-boundary}
u= \nabla_\nu u=0, \qquad V=0\quad\text{on } \del D,
\ee
where $\nu$ is the outward normal. These conditions are imposed on the auxiliary fields alone and allow the correction $P^*(u,V)$ to change the boundary values of the seed.   We prove the following lemma in~\autoref{app:projection-inverse} below, including the case of a smooth reference pair with a nonzero constraint source.

\begin{lemma}[A right inverse of the linearized constraints] \label{lem:projection-inverse}
Let $m>n/2+2$ be an integer, $q_{\rm proj}$ a smooth pair with positive metric, possibly with nonzero constraint source, and $P=D\Phi(q_{\rm proj})$ with the adjoint above. Suppose $D$ is connected and compact. On a domain with nonempty smooth boundary let $\mathcal V^m_{\rm bc}$ be the subspace of~\eqref{equa-troisespaces} satisfying~\eqref{eq:projection-boundary}. On a closed manifold take $\mathcal V^m_{\rm bc}=\mathcal V^m$ and assume $\ker P^*=\{0\}$. Then one has the isomorphism
\be
A\coloneqq PP^*:\mathcal V^m_{\rm bc} \longrightarrow\mathcal Y^m
\ee
In particular one obtains the bounded right inverse
\bel{eq:projection-R}
\mathcal R\coloneqq P^*A^{-1}:\mathcal Y^m\longrightarrow\mathcal X^m
\qquad P\mathcal R=I .
\ee
\end{lemma}

\paragraph{The nonlinear projection.}

Since $P\mathcal R=I$, $\mathcal R P$ is a bounded projection. Its range $\mathcal E^m=\mathcal R(\mathcal Y^m)=P^*(\mathcal V^m_{\rm bc})$ is closed. The decomposition
\be
\mathcal X^m= \ker P\oplus\mathcal E^m, \qquad I=(I- \mathcal R P)+ \mathcal R P,
\ee
allows us to reduce the nonlinear problem to an equation in $\mathcal E^m$. For a seed $q_{\rm seed}$ close to the reference pair, we seek an exact solution in the affine space $q_{\rm seed}+ \mathcal E^m$. The proof is given in~\autoref{app:projection-nonlinear} below.

\begin{theorem}[Local projection onto the constraint set]\label{thm:compact-seed-projection}
Let $D$ be a connected compact manifold of dimension $n\geq3$ with smooth, possibly empty boundary, and let $q_{\rm proj}$ be a smooth vacuum pair on $D$. Set $P=D\Phi(q_{\rm proj})$ and let $P^*$ be its formal adjoint for the $L^2$ inner products induced by $g_{\rm proj}$. If $\del D\ne\emptyset$, impose~\eqref{eq:projection-boundary} ($u=\nabla_\nu u=0$ and $V=0$) only on the auxiliary fields, leaving the physical tensors free at the boundary. If $D$ is closed, assume $\ker P^*=\{0\}$ at $q_{\rm proj}$ (no Killing initial data). Fix an integer $m>n/2+2$ and let $\mathcal R$ be the right inverse~\eqref{eq:projection-R} of~\autoref{lem:projection-inverse}.
Then there exist a neighborhood $\mathcal U$ of $q_{\rm proj}$ in $\mathcal X^m$ and a real analytic map $\operatorname{Sol}:\mathcal U\to\mathcal X^m$ with the following properties.
\begin{enumerate}

\item \textbf{Existence and regularity.}
For every $q_{\rm seed} \in\mathcal U$, the pair $q\coloneqq\operatorname{Sol}(q_{\rm seed})$ satisfies $\Phi(q) =0$ and belongs to $\mathcal X^m$, and one has the following \niceword{constraint correction estimate}
\bel{eq:projection-error}
\|q-q_{\rm seed} \|_{\mathcal X^m} \leq C_m\|\Phi(q_{\rm seed}) \|_{\mathcal Y^m}.
\ee

\item \textbf{Uniqueness.}
The solution is \emph{locally unique} among pairs in the affine space $q_{\rm seed}+ \mathcal E^m$. Moreover, $\operatorname{Sol}$ fixes every exact solution in $\mathcal U$ and satisfies $\operatorname{Sol}\circ\operatorname{Sol}=\operatorname{Sol}$ on each smaller neighborhood mapped into $\mathcal U$. Its differential at $q_{\rm proj}$ is $I- \mathcal R P$.

\item \textbf{Parametrization.}
In a neighborhood of $q_{\rm proj}$, the exact solutions are parametrized by $z\in\ker P$ via an analytic map $f$ from a neighborhood of zero in $\ker P$ to $\mathcal Y^m$, namely
\bel{eq:projection-chart}
q=q_{\rm proj}+z+ \mathcal R f(z), \qquad f(0) =0,\quad Df(0) =0,
\qquad \|f(z) \|_{\mathcal Y^m} \leq C_m\|z\|_{\mathcal X^m}^2.
\ee
\end{enumerate}
\end{theorem}

{For a differentiable family of exact data contained in this chart, differentiating $\operatorname{Sol}(q)=q$ in either parameter preserves its tangent vector. This applies to the two variations in~\autoref{prop:elephant-two-parameters} below. In~\autoref{prop:elephant-joint-law} below the projected approximations need only be sufficiently close in $C^1$ in the parameters at each fixed $L$. The required accuracy may depend on $L$, since a variation of the direction involves division by the initial speed.}

\paragraph{Prescribed constraint sources.}
To work across a boundary we will extend the reference data to a collar where the constraints need not vanish.
\begin{corollary}[Projection with prescribed constraint sources]\label{cor:projection-prescribed}
Under the hypotheses of~\autoref{lem:projection-inverse}, for $(q_{\rm seed},F)$ near $(q_{\rm proj},\Phi(q_{\rm proj}))$ in $\mathcal X^m\times\mathcal Y^m$, one obtains a locally unique pair $q\in q_{\rm seed}+\mathcal E^m$ depending analytically on the two arguments, with $\Phi(q)=F$ and
\bel{eq:projection-prescribed}
\|q-q_{\rm seed} \|_{\mathcal X^m} \leq C_m\|\Phi(q_{\rm seed})-F\|_{\mathcal Y^m}.
\ee
In particular one has $q=q_{\rm seed}$ when $\Phi(q_{\rm seed})=F$.
\end{corollary}
\begin{proof}
The derivative in $y$ of $\Phi(q_{\rm seed}+\mathcal R y)-F$ at the reference point with $y=0$ is the identity. We apply the analytic implicit function theorem. At $F=\Phi(q_{\rm seed})$ uniqueness gives $y=0$. Integrating the bounded derivative in $F$ along the segment from this value to the prescribed source gives~\eqref{eq:projection-prescribed} after shrinking the neighborhoods.
\end{proof}

\subsection{Gevrey regularity of the projection}

\paragraph{Local translations and Gevrey regularity.}
Local translations in the implicit equation show that the Sobolev projection preserves the Gevrey order, allowing a smaller radius (cf.~\autoref{app:projection-Gevrey} below).

\Needspace{4\baselineskip}
\begin{proposition}[Preservation of Gevrey regularity]\label{prop:projection-Gevrey}
Assume the hypotheses of Theorem~\ref{thm:compact-seed-projection} for the vacuum projection, or those of \autoref{cor:projection-prescribed}. Let the atlas of $D$, the boundary charts when present and the reference pair be of Gevrey class $s>1$. The first two conclusions concern the vacuum projection.

\bei

\item If a seed data set in $\mathcal U$ has Gevrey regularity of order $s$, its projected solution has the \emph{same Gevrey order} locally in the interior of $D$. If $D$ is closed, it has that regularity on all of $D$, with a possibly smaller positive radius.

\item On each compact subset of the interior, a uniform positive radius and a uniform Gevrey bound hold for seeds with a fixed Gevrey bound at a fixed positive radius and contained in a sufficiently small Sobolev neighborhood of the reference pair.

\item The same conclusion holds for the prescribed-source projection~\eqref{eq:projection-prescribed} under the same seed bounds if the sources have uniformly bounded Gevrey norms at a fixed positive radius and lie in a sufficiently small Sobolev neighborhood of the reference source. This includes Gevrey reference pairs with nonzero constraint source, provided the right inverse of Lemma~\ref{lem:projection-inverse} exists.
\eei
\end{proposition}

\paragraph{Estimates for the correction.}
Regularity alone gives no estimate proportional to the constraint defect. In the coordinate Gevrey spaces $\mathcal D_{s,r}(D)$ with norm~\eqref{eq:projection-Gnorm}, we estimate the correction by the constraint residual, allowing different radii (cf.~\autoref{app:projection-defect} below).

\begin{proposition}[Gevrey estimate for the correction]\label{prop:projection-Gevrey-defect}
Under the prescribed-source hypotheses of Proposition~\ref{prop:projection-Gevrey}, fix a compact Gevrey-$s$ subdomain $D'$ of the interior of $D$ (or take $D'= D$ when $D$ is closed). Fix a positive radius $r$ and a finite bound for the seed and the prescribed source in $\mathcal D_{s,r}(D)$. Suppose also that the reference pair is of this class, decreasing $r$ if necessary. Fix $0<r_1<r$ small enough for a uniform bound on the defect, which follows from the products, analytic compositions and finite derivative shifts of~\autoref{subsec:Gevrey-calculus}. On a sufficiently small fixed Sobolev neighborhood there exist $C>0$ and $0<r_*<r_1$ such that
\bel{eq:projection-Gevrey-defect}
\|q-q_{\rm seed} \|_{s,r_*;D'}
\leq C\|\Phi(q_{\rm seed})-F\|_{s,r_1;D},
\ee
where $r_*$ may depend on $r_1$. The constants depend on the radii, the reference pair, the prescribed uniform bounds, the Sobolev inverse and the coordinate cover, but not on the particular defect. The conclusion also holds for the fixed-adjoint projection of Proposition~\ref{prop:projection-regular-center} below in \autoref{subsec:projection-closed} when the adjoint reference is Gevrey, even for an exact center of finite Sobolev regularity.
\end{proposition}

\paragraph{Extension at a fixed Gevrey radius.}
To obtain a uniform radius up to the boundary, we extend the seed and its constraint residual using the following bounded linear map (cf.~\autoref{app:projection-extension} below).

\begin{lemma}[Gevrey extension with a smaller radius]\label{lem:projection-Gevrey-extension}
Let $s>1$, and let $D\Subset\operatorname{int} D_1$, where $D$ is a compact Gevrey-$s$ domain in a compact Gevrey-$s$ manifold $D_1$ with nonempty smooth Gevrey boundary. For each fixed $r>0$ and tensor type there are $0<r_1<r$ and a bounded linear extension
\bel{eq:projection-extension}
\operatorname{Ext}_r:\mathcal D_{s,r}(D) \longrightarrow\mathcal D_{s,r_1}(D_1), \qquad
(\operatorname{Ext}_r f)|_D=f.
\ee
The extension and the output radius may depend on $r$.
\end{lemma}

\paragraph{Projection up to the boundary.}

We attach a collar to the Gevrey domain $D$ and fix a larger compact Gevrey manifold $D_1$ with $D\Subset\operatorname{int} D_1$. The physical tensors on $D$ have free boundary values. Fix a Gevrey extension $\overline q$ of $q_{\rm proj}$ with positive-definite metric on $D_1$ (decrease the collar if necessary). Its constraint source vanishes on $D$ and may be nonzero on the collar. We construct a prescribed-source solution on $D_1$ and restrict it to $D$, which lies in the interior of the enlarged domain. The proof is given in~\autoref{app:projection-boundary} below.

\begin{theorem}[Gevrey projection up to the boundary]\label{thm:projection-Gevrey-boundary}
Let $D$ be a connected compact Gevrey-$s$ manifold, $s>1$, with nonempty Gevrey boundary, and let $q_{\rm proj}$ be a Gevrey-$s$ vacuum data set. For every sufficiently small fixed radius $r>0$, there exist $r_*>0$, $\eta>0$, and a continuous seed-to-solution map $\operatorname{Sol}_r$ on the ball
\be
\mathcal U_r\coloneqq\{q_{\rm seed}:\|q_{\rm seed}-q_{\rm proj} \|_{s,r;D}<\eta\},
\ee
with values in $\mathcal D_{s,r_*}(D)$ (for the pair of tensors), such that the output satisfies the vacuum constraints and the map fixes every vacuum seed in $\mathcal U_r$. In particular the solution has the same Gevrey index, including at the boundary. The map is obtained using fixed extensions and a fixed auxiliary adjoint on $D_1$. The projection direction in the enlarged domain is independent of the seed. Moreover, for some $0<r_2<r$ and after decreasing $r_*$ if needed, the correction satisfies $\|\operatorname{Sol}_r(q_{\rm seed})-q_{\rm seed} \|_{s,r_*;D} \leq C\|\Phi(q_{\rm seed}) \|_{s,r_2;D}$. At fixed input radius $r$, the map into $\mathcal X^m(D)$ is real analytic. Its derivative acts as the identity on tangents of exact curves differentiable in the input space.
\end{theorem}

This map can differ from the free boundary Sobolev projection. Its analyticity into $\mathcal X^m(D)$ concerns seeds in the fixed Gevrey space, since the extensions in~\eqref{eq:projection-boundary-source} below are bounded in those norms.

\subsection{Probability measures on vacuum initial data}

\paragraph{Restriction of the Gaussian perturbations.}
We denote by $\pibf_{\rm seed}$ the law of the pair on $D$. We may restrict the pair sampled on $\widehat{\Mcal}$ or restrict only the two centered perturbations and add them to a prescribed mean on $D$. For the Sobolev law with critical order $N$ we take $m<N$. For the Gevrey law with covariance parameter $R_{\mathrm{cov}}$ we take $0<\rho<R_{\mathrm{cov}}^{1/s}/2$.

\begin{lemma}[Positive probability of small constraint defects]\label{prop:projection-positive}
Let $m>n/2+2$ be an integer and $q_{\rm proj}\in\mathcal X^m$ a vacuum pair. Suppose $\pibf_{\rm seed}$ is concentrated on $\mathcal X^m$ and every $\mathcal X^m$ neighborhood of $q_{\rm proj}$ has positive $\pibf_{\rm seed}$-measure. Then, for every $\varepsilon>0$ and $\delta>0$, one has
\be
\pibf_{\rm seed}\bigl(g>0,\ \|q-q_{\rm proj}\|_{\mathcal X^m}<\delta,\ \|\Phi(q)\|_{\mathcal Y^m}<\varepsilon\bigr)>0.
\ee
\bei
\item
For the Sobolev law of~\autoref{sec:distrib} the support and concentration assumptions hold when $N>m$ and the mean equals the reference pair in $\mathcal X^m$. The same conclusion holds after restriction from the closed reference manifold.
\item For the Gevrey law with mean $q_{\rm proj} \in\mathcal X^m$, the conclusions hold at every finite Sobolev order $m$ for which the mean has this regularity, since the centered perturbation belongs almost surely to every finite Sobolev space.
\eei
\end{lemma}

\begin{proof}
The set of positive-definite metrics is open at $g_{\rm proj}$ in $H^m$. On a sufficiently small ball about $q_{\rm proj}$, the mean-value estimate gives $\|\Phi(q) \|_{\mathcal Y^m} \leq C\|q-q_{\rm proj} \|_{\mathcal X^m}$, since $\Phi(q_{\rm proj}) =0$. Choose a ball of radius less than $\delta$ and $\varepsilon/C$, also small enough for positivity. Its probability is positive by hypothesis. For the reference laws, the centered perturbations belong to $H^m$ almost surely and every $H^m$ ball about zero has positive probability (cf.~Proposition~\ref{prop:truncation-proba}). Restriction is continuous in these norms and the mean on $D$ is $q_{\rm proj}$. Independence of the two centered tensors gives positive probability in $\mathcal X^m$.
\end{proof}

\paragraph{The projected measure.}
We condition on an open set of seeds inside the domain of one fixed projection and then solve the constraints. In~\autoref{subsec:angular-rank} we use the same map for the entire neighborhood.

\begin{definition}\label{def:projected-measure}
Let $\mathcal U$ be an open set of seeds with positive-definite metric on which the chosen projection $\operatorname{Sol}$ is defined, and suppose $\pibf_{\rm seed}(\mathcal U)>0$. One first normalizes the restriction of the seed law to $\mathcal U$. One defines the \niceword{projected measure on vacuum initial data} by
\bel{eq:projection-pushforward}
\pibf_{\rm constr} \coloneqq\operatorname{Sol}_*\bigl(\pibf_{\rm seed}(\,\cdot\mid\mathcal U) \bigr).
\ee
Explicitly, for every Borel subset $B$ of $\mathcal X^m$, one has
\be
\pibf_{\rm constr}(B)=\frac{\pibf_{\rm seed}\bigl(\{q\in\mathcal U:\operatorname{Sol}(q)\in B\}\bigr)}{\pibf_{\rm seed}(\mathcal U)}.
\ee
For the intrinsic Gevrey projection of Theorem~\ref{thm:projection-Gevrey-boundary}, $\mathcal U$ is replaced by $\mathcal U_r$ and $\operatorname{Sol}$ by $\operatorname{Sol}_r$. In the alternative ambient construction the solution map is followed by restriction to $D$. When the seed space carries a stronger Hilbert topology, the conditioning takes place in that space and the output Borel sets may still be taken in $\mathcal X^m(D)$. If the map is continuous into a fixed Gevrey space one may also use its Borel sets.
\end{definition}

Continuity of the solution map ensures measurability, and the projected law is concentrated on exact vacuum data. On a bounded projection neighborhood with bounded image, any nonconstant projected law is non-Gaussian. Indeed a nonconstant Gaussian law has an unbounded scalar projection. The set of Gevrey-$s$ tensors is Borel in the Sobolev space. In each of finitely many charts we use a countable union over positive rational radii and integer bounds and a countable intersection of bounds on partial sums of the squared norm. These conditions are Borel, since the weak derivative norms on the fixed coordinate subdomains, extended by $+ \infty$ when the derivatives do not belong to $L^2$, are lower semicontinuous in $L^2$. Thus fixed-radius Gevrey balls are measurable in the Sobolev space as well.  For an open ball we take the union over rational upper bounds strictly below its squared radius.

\paragraph{Uniform Gevrey bounds.}
We combine the spectral regularity of the Gaussian perturbations with the derivative estimates for the constraint projection, in order to obtain a common positive output radius on an event of positive probability.

\begin{theorem}[Uniform Gevrey bounds for projected random data]\label{thm:projection-random-Gevrey}
Let $D$ be a connected compact domain of the closed Gevrey-$s$ manifold $\widehat{\Mcal}$ with fixed finite Gevrey coordinate covers, possibly $\widehat{\Mcal}$ itself, and let $q_{\rm proj}$ be a Gevrey-$s$ vacuum pair on $D$, $s>1$.
Let $q_{\rm seed}=q_{\rm proj}+(X|_D,Y|_D)$, where $X$ and $Y$ are independent centered Gaussian symmetric two-tensors on $\widehat{\Mcal}$, each with covariance~\eqref{equa-Gauss-Gevrey}. Fix a spectral radius $0<\rho<R_{\mathrm{cov}}^{1/s}/2$.
Assume that for some $r>0$ and $C>0$ the restriction of any tensor $X\in\Gcal_{s,\rho}(L_{\mathrm B})$ satisfies
\be
\|X|_{D} \|_{s,r;D} \leq C\|X\|_{\Gcal_{s,\rho}(L_{\mathrm B})},
\ee
where the restriction is the identity when $D= \widehat{\Mcal}$. One uses this bound componentwise for the two tensors. Suppose also that either $\del D\ne\emptyset$ and the boundary has Gevrey-$s$ regularity, or $D$ is closed and the reference pair has no Killing initial data. Then, after conditioning on an event of positive probability, the seed-to-solution map yields a probability measure concentrated on vacuum initial data of Gevrey class $s$, with a uniform positive coordinate Gevrey radius and a uniform finite Gevrey bound.
\end{theorem}

The projection center need only solve the constraints on $D$. We do not extend it as a vacuum solution to $\widehat{\Mcal}$. For a Gevrey-$s$ metric $\gref$ on the closed manifold, the restriction estimate follows from~\autoref{prop:projection-gevrey-metric} below. The output bounds may depend on the center, particularly as one approaches symmetric data.

\begin{proof}
We decrease $r$ if necessary so that $q_{\rm proj}$ has finite norm at radius $r$. The coordinate Gevrey space of tensor pairs embeds continuously into $\mathcal X^m$. By the spectral comparison, a ball of radius $\delta$ about $q_{\rm proj}$ in the coordinate Gevrey norm $\|\cdot\|_{s,r;D}$ contains the translate by $q_{\rm proj}$ of the image of the centered spectral ball of radius $\delta/C$. Here $C$ bounds the comparison for pairs. Independence and~\autoref{prop:truncation-proba} give this ball positive probability. We condition on a sufficiently small such ball. On a closed manifold the Sobolev projection and~\autoref{prop:projection-Gevrey} give a uniform Gevrey radius and bound for the image. On a domain with boundary we use~\autoref{thm:projection-Gevrey-boundary}. The maps are continuous on the ball with values in $\mathcal X^m$ and, after decreasing the output radius, in a fixed coordinate Gevrey space. The pushforwards of the conditioned law have the stated concentration property. The covariance parameter $R_{\mathrm{cov}}$ governs the seed distribution, while the projection estimates determine the output radius.
\end{proof}

\paragraph{Support of the projected measure.}

The Gaussian mean and the reference pair defining the projection may be chosen separately. Support in the seed topology determines which projection neighborhoods have positive probability.
\begin{proposition}[Support of the projected measure]\label{prop:projection-support}
Let $\mathcal X$ be the separable Hilbert space of seeds, $S=\operatorname{supp}\pibf_{\rm seed}$ and $\mathcal U\subset\mathcal X$ open of positive probability. For a continuous projection $\operatorname{Sol}:\mathcal U\to\mathcal Z$ into the output Sobolev or fixed-radius Gevrey space, including restriction when appropriate, one has
\bel{eq:projection-support}
\operatorname{supp} \pibf_{\rm constr} = \overline{\operatorname{Sol}(S\cap\mathcal U)}^{\,\mathcal Z}.
\ee
\end{proposition}
\begin{proof}
Every neighborhood of the image of a point in $S\cap\mathcal U$ has an open inverse image of positive conditioned probability. Conversely the seed belongs to $S$ almost surely by separability, so the closed set on the right has full projected measure.
\end{proof}
In particular every exact seed in $S\cap\mathcal U$ belongs to the output support, after restriction if required. To keep the entire closure in the vacuum set we choose a neighborhood with a uniform lower metric bound and use continuity of $\Phi$. A limit point need not be attained. Continuity at a smaller Gevrey radius follows from uniform bounds and the argument at the end of the proof of~\autoref{thm:projection-Gevrey-boundary}, also on a closed manifold.

\subsection{Projection near symmetric data on closed manifolds}\label{subsec:projection-closed}

\paragraph{Killing initial data and the reduced constraint equation.}
For the alternative projection on $D= \widehat{\Mcal}$, the kernel condition of~\autoref{lem:projection-inverse} must be addressed. At a vacuum reference pair, the elements of $\mathcal K\coloneqq\ker P^*$ are the lapse and shift of spacetime Killing fields, up to the normalization of the constraints. This identification underlies Moncrief's analysis of linearization stability~\cite{MoncriefLinearizationI}. We call these pairs \niceword{Killing initial data}, following Beig and Chru\'sciel~\cite{BeigChruscielKID}. Each independent pair gives one scalar equation in the following reduction. By the mixed elliptic estimate in~\autoref{app:projection-inverse} the kernel is smooth and finite dimensional. The fixed $L^2$ projection and its complement act boundedly on $\mathcal Y^m$ and $\mathcal V^m$, using the reference metric to identify one-forms with vectors.

\begin{proposition}[The finite-dimensional obstruction to solving the constraints]\label{prop:projection-kid}
Let $D$ be a connected closed manifold with the smooth vacuum reference pair and the Sobolev spaces introduced above. Denote by $\Pi$ the fixed $L^2(g_{\rm proj})$ orthogonal projection onto $\mathcal K$, identifying the one-form component of the residual with a vector field using $g_{\rm proj}$. For seeds sufficiently close to $q_{\rm proj}$, there is a unique small correction $P^*w$, with $w\in\mathcal V^m\cap\mathcal K^\perp$, such that
\be
(I- \Pi) \Phi(q_{\rm seed}+P^*w) =0.
\ee
The exact constraint equation is equivalent to the remaining finite-dimensional equation
\bel{eq:projection-obstruction}
\mathcal B(q_{\rm seed}) \coloneqq\Pi\Phi(q_{\rm seed}+P^*w(q_{\rm seed})) =0.
\ee
Both $w$ and $\mathcal B$ depend analytically on the seed, and $\mathcal B(q_{\rm proj})=0$, $D\mathcal B(q_{\rm proj})=0$.
\end{proposition}
\begin{proof}
The coercivity argument in~\autoref{app:projection-inverse} applies on $\mathcal K^\perp$ by compactness. By elliptic regularity and self-adjointness, the smooth finite-dimensional kernel of $PP^*$ is also its cokernel. Thus the operator is invertible between the corresponding orthogonal complements in the auxiliary and source spaces. The analytic implicit function theorem gives the projected solution and its analytic dependence on the seed. The derivative of the obstruction at $q_{\rm proj}$ vanishes since $\Pi P=0$.
\end{proof}

\paragraph{Quadratic obstructions at symmetric data.}
At symmetric data the reduced equation has vanishing first derivative. Its quadratic term gives a necessary condition for linearized solutions to be tangent to curves of exact solutions~\cite{FischerMarsdenLinearization,MoncriefLinearizationII,ArmsMarsdenMoncrief}.

To make the obstruction at a symmetric reference pair explicit, let $z\in\ker P$ and let $q(\lambda)$ be a twice differentiable curve of vacuum solutions through $q_{\rm proj}$ with $q'(0) =z$. The second derivative of $\Phi(q(\lambda))=0$ at zero is $Pq^{\prime\prime}(0)+D^2 \Phi(q_{\rm proj})[z,z]=0$. Taking the scalar product with any $\zeta\in\mathcal K$ eliminates the first term and gives the necessary condition
\bel{eq:projection-Taub}
\langle D^2 \Phi(q_{\rm proj})[z,z],\zeta\rangle_{L^2(g_{\rm proj})} =0.
\ee
For example, on a flat torus at $(g_{\rm flat},0)$, take $z=(0,\vK_1)$ with $\vK_1$ a nonzero constant trace-free symmetric tensor. Then $Pz=0$ and $(1,0)\in\mathcal K$, whereas the integral in~\eqref{eq:projection-Taub} equals $-2 \int_D|\vK_1|^2 \,d\vol_{g_{\rm flat}}<0$. Thus a chart parametrized by all of $\ker P$ cannot hold at this reference pair. Here the second fundamental form vanishes. At the Kasner torus of~\autoref{subsec:projection-kasner} below the mean curvature is nonzero. We will construct a curve of exact data there, since a linearized solution alone need not be tangent to such a curve. On domains with boundary the construction above permits corrections at the boundary and eliminates the adjoint kernel. Prescribing the boundary traces or keeping the correction supported away from the boundary is a different deformation problem and may restore obstructions.

\paragraph{The inverse near a symmetric reference pair.}
Let $q_\star$ be a smooth vacuum pair on a connected closed manifold, with nonzero adjoint kernel $\mathcal K$. In this paragraph we use the splitting at $q_\star$, with $P_\star\coloneqq D\Phi(q_\star)$, $\Pi$ as above and $Q\coloneqq I-\Pi$. Write $P_q\coloneqq D\Phi(q)$ and use fixed Sobolev norms. For $q$ in a sufficiently small $\mathcal X^m$ neighborhood of $q_\star$, every bounded right inverse $R_q$ of $P_q$ satisfies
\bel{eq:KID-lower}
 1\leq \|\Pi(P_q-P_\star)\|_{\mathcal X^m\to\mathcal Y^m}
              \|R_q\|_{\mathcal Y^m\to\mathcal X^m}
 \leq C\|q-q_\star\|_{\mathcal X^m} \|R_q\|_{\mathcal Y^m\to\mathcal X^m}.
\ee
Indeed we apply $\Pi P_qR_q=\Pi$ to a source in $\mathcal K$ of unit $\mathcal Y^m$ norm and use $\Pi P_\star=0$. The second inequality follows from local boundedness of $D^2 \Phi$. Thus even along regular vacuum pairs the full inverse necessarily becomes unbounded. We now isolate the loss in a matrix of size $\dim\mathcal K$. Identify the source one-forms with vector fields by the fixed metric at $q_\star$. Define $T_q$ by
\be
 (T_q w,h)_{q}=(w,P_q h)_\star,
\ee
where the scalar products are the $L^2$ products on tensor pairs at $q$ and on sources at $q_\star$, respectively. The source product keeps $\Pi$ fixed. This amounts to composing the usual formal adjoint at $q$ with the invertible change of density and metric on its arguments. The change of arguments preserves $\mathcal V^m$, since it acts by multiplication separately on the scalar and vector components. In particular the adjoint range is unchanged. For $q$ sufficiently close in $\mathcal X^{m+4}$, put
\be
 A_q\coloneqq P_qT_q,\qquad
 G_q\coloneqq (QA_q|_{Q\mathcal V^m})^{-1}Q,\qquad
 W_q\zeta\coloneqq\zeta-G_q A_q\zeta\quad(\zeta\in\mathcal K).
\ee
Here the inverse acts on $Q\mathcal Y^m$. At $q_\star$ it exists by the argument for the orthogonal complement above. It remains uniformly bounded by perturbation, since $T_q:\mathcal V^m\to\mathcal X^m$ depends analytically on the coefficients in $\mathcal X^{m+4}$ by Sobolev multiplication. Thus $G_q$ solves the complementary equation and $W_q$ lifts the missing component, with $QA_qW_q=0$ and $\Pi W_q=I$ on $\mathcal K$.

\Needspace{4\baselineskip}
\begin{proposition}[Reduction to the adjoint kernel]\label{prop:KID-matrix}
Let $q$ be sufficiently close to the smooth symmetric vacuum pair $q_\star$ in $\mathcal X^{m+4}$, with the fixed norms of~\eqref{equa-troisespaces}. For the complementary inverse $G_q$ and lift $W_q$ above, let $H_q=T_qW_q$ and let $S_q=\Pi A_qW_q$ be the Schur complement on $\mathcal K$. One has
\be
 (S_q\zeta,\xi)_\star=(H_q\zeta,H_q\xi)_q .
\ee
The linearization $P_q$ is onto if and only if $S_q$ is invertible. In this case the right inverse with values in the adjoint range is
\bel{eq:KID-matrix}
 \mathcal R_q f=T_qG_q f+
 H_q S_q^{-1} \Pi(f-A_qG_q f).
\ee
In particular, with the fixed norm on $\mathcal K$, one has
\be
 \|H_qS_q^{-1} \|_{\mathcal K\to\mathcal X^m}
 \leq \|\mathcal R_q\|_{\mathcal Y^m\to\mathcal X^m}
 \leq C\bigl(1+ \|H_qS_q^{-1} \|_{\mathcal K\to\mathcal X^m} \bigr),
\ee
where $\mathcal K$ carries the induced $\mathcal Y^m$ norm and $C$ is uniform in the indicated neighborhood.
\end{proposition}

\begin{proof}
By construction $QA_qW_q=0$ and $\Pi W_q=I$ on $\mathcal K$. Testing $A_qW_q\zeta$ against $W_q\xi$ gives the Gram identity. If $S_q\zeta=0$ for some nonzero $\zeta$, then $T_qW_q\zeta=0$ and the nonzero functional $(W_q\zeta,\cdot)_\star$ annihilates the range of $P_q$. Conversely the equation $QA_qw=Qf$ determines $w=G_q f+W_q\zeta$ with $\zeta= \Pi w$. Its remaining component is $S_q\zeta= \Pi(f-A_qG_q f)$. This proves~\eqref{eq:KID-matrix} and uniqueness in the adjoint range. The uniform bounds on $T_qG_q$ and $\Pi(I-A_qG_q)$ give the upper estimate with $\|H_qS_q^{-1}\|$. For $f\in\mathcal K$, $G_q f=0$ and $\Pi f=f$, giving the lower estimate.
\end{proof}

\paragraph{The size of projection neighborhoods.}
Let $q$ now be a vacuum pair in the above neighborhood at which $P_q$ is onto. We call such a pair regular. Write $M_q\coloneqq\max(1,\|\mathcal R_q\|_{\mathcal Y^m\to\mathcal X^m})$, and let $C_\Phi\geq1$ bound $\|D^2 \Phi\|$ on a fixed ball around $q_\star$ with positive-definite metrics. Shrink the neighborhood of $q_\star$ and choose $c>0$ so that $3C_\Phi c\leq1/2$ and the balls of radius $3c$ about all these $q$ lie in the fixed ball. A seed $b$ satisfying
\bel{eq:KID-seed-test}
 \|b-q\|_{\mathcal X^m}<c/M_q,\qquad
 \|\mathcal R_q\Phi(b)\|_{\mathcal X^m}<c/M_q
\ee
admits a correction $h$ in the adjoint range with
\be
 \Phi(b+h)=0,\qquad
 \|h\|_{\mathcal X^m} \leq2 \|\mathcal R_q\Phi(b)\|_{\mathcal X^m}.
\ee
Indeed, on the closed ball of radius $2c/M_q$ in that range the map $h\mapsto h-\mathcal R_q\Phi(b+h)$ has differential of norm at most $3C_\Phi c$, since $\mathcal R_q P_q$ is the identity there. The image of zero has norm less than $c/M_q$, so the map preserves the ball and is a contraction. Its fixed point solves the constraint equations by $P_q\mathcal R_q=I$. The differential bound also gives analytic dependence on the seed by the implicit function theorem. In particular a defect of norm less than $c/M_q^2$ suffices under the first condition in~\eqref{eq:KID-seed-test}. Formula~\eqref{eq:KID-matrix} provides the more precise test by separating the finite-dimensional part of the actual residual. For initial inequalities with margin $2 \eta$ and Lipschitz constant $C_{\mathscr F}$ on this neighborhood it suffices to require $2C_{\mathscr F} \|\mathcal R_q\Phi(b)\|_{\mathcal X^m}<\eta$ to preserve a margin $\eta$.

\paragraph{Projection near a regular vacuum pair.}
On a closed manifold with a symmetric mean, we may use any sufficiently regular vacuum projection center $q_0$ in the Sobolev support of the reference law, with $\ker D\Phi(q_0)^*= \{0\}$. Its projection neighborhood has positive probability for the original measure. We distinguish a regular exact data set $q_0$ from the reference pair $b_0$ used to define the fixed adjoint. This distinction is useful for Gevrey regularity. The proof is given in~\autoref{app:projection-regular-center} below.

\begin{proposition}[Gevrey projection with a fixed regular adjoint]\label{prop:projection-regular-center}
Let $D$ be connected, closed and Gevrey-$s$, $s>1$. Let $q_0$ be a vacuum data set in $\mathcal X^{m+4}$ without Killing initial data. Then there is a Gevrey-$s$ reference pair $b_0$ arbitrarily close to $q_0$ in $H^{m+4}$ such that a vacuum projection with this fixed adjoint exists on a Sobolev neighborhood of $q_0$, with correction in the range of $D\Phi(b_0)^*$. It satisfies the estimate~\eqref{eq:projection-error}, fixes exact solutions, and preserves the Gevrey index of Gevrey seeds, even if $q_0$ itself is not Gevrey. In particular there are Gevrey-$s$ vacuum data without Killing initial data arbitrarily close to $q_0$ in $H^m$.
\end{proposition}

\subsection{Quantitative projection near a Kasner torus}
\label{subsec:projection-kasner}
\paragraph{Exact vacuum data near a symmetric Kasner pair.}
The translations of a Kasner torus leave $n$ components of the momentum equation outside the range of its linearization. We construct a curve of exact data along which these components reappear to first order. This both locates the singular part of the inverse and gives a larger guaranteed neighborhood than the sufficient test on the full defect in~\eqref{eq:KID-seed-test}.

For background on potentials for the linearized constraints in $n=3$ see Beig and Chru\'sciel~\cite{BeigChruscielLinearised}. Here we construct periodic modes directly in all dimensions $n\geq3$. The proof is in~\autoref{app:projection-kid-examples} below.

\begin{theorem}[Quantitative projection near a Kasner torus]\label{thm:projection-kasner}
Let $n\geq3$ and $\Mcal=D=\widehat{\Mcal}=(\RR/2\pi\mathbb Z)^n$. Let $q_\star=(g_\star,\vK_\star)$ be a constant diagonal Kasner pair of nonzero mean curvature in these coordinates. Use the spaces~\eqref{equa-troisespaces}, and let $\Pi$ be the $L^2(g_\star)$ projection onto the part of the momentum constraint that is constant in space, with $Q=I-\Pi$. For each fixed integer $m>n/2+2$ one obtains a real analytic family $q_\epsilon$ of vacuum data through $q_\star$ with $\|q_\epsilon-q_\star\|_{\mathcal X^{m+4}}\simeq|\epsilon|$. For $0<|\epsilon|\leq\epsilon_0$ the following estimates are uniform in $\epsilon$, with constants allowed to depend on $m$, the fixed norms, $q_\star$ and the family.
\bei
\item The pair $q_\epsilon$ has no Killing initial data. The right inverse $\mathcal R_\epsilon$ of $D\Phi(q_\epsilon)$ with values in the range of its adjoint satisfies
\bel{eq:KID-sharp}
 \|\mathcal R_\epsilon f\|_{\mathcal X^m}
 \leq C\bigl(\|Qf\|_{\mathcal Y^m}+|\epsilon|^{-1} \|\Pi f\|_{\mathcal Y^m} \bigr),
 \qquad
 \|\mathcal R_\epsilon\|_{\mathcal Y^m\to\mathcal X^m} \simeq|\epsilon|^{-1}.
\ee
\item On the ball $\|b-q_\epsilon\|_{\mathcal X^m}<c|\epsilon|$ there is an analytic vacuum projection $\operatorname{Sol}_\epsilon$ fixing all vacuum seeds in the ball, with locally unique correction in the adjoint range at $q_\epsilon$. It satisfies
\bel{eq:KID-correction}
 \|\operatorname{Sol}_\epsilon(b)-b\|_{\mathcal X^m}
 \leq C\bigl(\|Q\Phi(b)\|_{\mathcal Y^m}
       +|\epsilon|^{-1} \|\Pi\Phi(b)\|_{\mathcal Y^m} \bigr)
 \leq C'\|b-q_\epsilon\|_{\mathcal X^m}.
\ee
\item In flat coordinates, fix $s>1$, $r>0$ and a finite bound $M$. If in addition $\|b-q_\epsilon\|_{s,r;\Mcal} \leq M|\epsilon|$, there are $0<r_*<r$ and $C_M$ independent of $\epsilon$ such that
\bel{eq:KID-gevrey}
 \|q_\epsilon-q_\star\|_{s,r_*;\Mcal}+
 \|\operatorname{Sol}_\epsilon(b)-q_\star\|_{s,r_*;\Mcal} \leq C_M|\epsilon|.
\ee
\eei
\end{theorem}

The loss $|\epsilon|^{-1}$ in~\eqref{eq:KID-sharp} is necessary by~\eqref{eq:KID-lower}. The radius $c|\epsilon|$ is guaranteed by the construction. We make no optimality claim for this radius.

\paragraph{Positive probability and support near Kasner data.}
We distinguish a family of projections at regular centers from a single probability measure having the symmetric datum in its support.

\begin{corollary}[Projected laws accumulating at Kasner data]\label{cor:kasner-projected-laws}
In the setting of~\autoref{thm:projection-kasner}, take the Gevrey product law~\eqref{equa-Gauss-Gevrey} with flat reference metric and mean $q_\star$ or zero. Fix $s>1$, $0<\rho<R_{\mathrm{cov}}^{1/s}/2$ and a sufficiently small coordinate radius $r>0$. There exist $\delta>0$, $0<r_*<r$ and $C$ independent of sufficiently small nonzero $\epsilon$ with the following properties.
\bei
\item The ball $\|b-q_\epsilon\|_{s,r;\Mcal}<\delta|\epsilon|$ has positive seed probability. Conditioning on this ball and applying $\operatorname{Sol}_\epsilon$, one obtains vacuum data at distance at most $C|\epsilon|$ from $q_\star$ in $\mathcal D_{s,r_*}(\Mcal)$.
\vskip.2cm
\item By conditioning on a disjoint union of such balls and projecting on each, one obtains a single probability measure on vacuum data whose support at a common smaller Gevrey radius contains $q_\star$.
\eei
\end{corollary}
\begin{proof}
\noindent{\bf 1.} \emph{One center.} Choose $r$ small enough for the spectral comparison of~\autoref{thm:projection-random-Gevrey} and the uniform analytic bound on $(q_\epsilon-q_\star)/\epsilon$ proved in~\autoref{app:projection-kid-examples} below. We use a finite cover by lifts of the periodic coordinates. The changes of coordinates are translations, so finite overlap gives equivalence of the coordinate Gevrey norm with the same sum of integrals over the whole torus. Parseval's identity at each derivative order and dominated convergence in~\eqref{eq:projection-Gnorm} show that the Fourier truncations of $q_\epsilon$ converge in this norm. Both $Z$ and every truncation belong to the spectral space. By the spectral comparison, the inverse image of the ball is thus open and nonempty there. Proposition~\ref{prop:truncation-proba} gives the claim. We choose $\delta$ small enough for the embedding into $\mathcal X^m$ to put the ball in the domain of the theorem. Applying~\eqref{eq:KID-gevrey} with $M=\delta$, conditioning on this ball and projecting gives vacuum data within $C|\epsilon|$ of $q_\star$ at a common positive coordinate Gevrey radius. The probability of the conditioning ball tends to zero as $\epsilon\to0$, since it lies in a shrinking ball about $q_\star$ and even one nondegenerate Gaussian coefficient has no atom.

\vskip.2cm
\noindent{\bf 2.} \emph{One measure.} In the input coordinate Gevrey norm the distance from $q_\epsilon$ to $q_\star$ is between $c_1|\epsilon|$ and $C_1|\epsilon|$ for some $c_1>0$, by the nonzero first variation and the uniform analytic bound. We choose $\delta<c_1/2$ as above and a positive geometric sequence $\epsilon_j\downarrow0$ with ratio less than $(c_1-\delta)/(C_1+ \delta)$. The corresponding open balls are disjoint. We condition the original law on their union and apply $\operatorname{Sol}_{\epsilon_j}$ on the $j$-th ball. The resulting map is Borel into $\mathcal X^m$ by continuity on each ball, and also into a common smaller Gevrey space by the uniform bound and the interpolation argument following~\eqref{eq:projection-support}. Every neighborhood of $q_\star$ in this latter space contains the images of all sufficiently late balls, each of positive probability. This construction uses the same projection for all the observers of any given seed. We use separate analytic maps on balls avoiding $q_\star$.
\end{proof}

\section{Initial rolling data and the distribution of directions}
\label{sec:initial-rolling-probability}

We construct a probability law on vacuum data satisfying the initial rolling conditions on a common spatial region. We project once on this region before choosing an observer. For $4\leq n\leq9$ we vary the initial Kasner direction within the constraint set and combine local laws to obtain a bounded initial angular density, uniformly in the initial scale. We distinguish this construction from the estimates along the evolution in~\autoref{sec:ridge-probability} below. For $n=3$ the initial velocity varies in space and the two coupled wall coefficients require separate estimates. Finally we give a criterion that converts a bound on the probability of first failures into a positive fraction of centers for a single vacuum datum.

\subsection{Initial rolling data on a common spatial region}
\label{subsec:common-observers}
\paragraph{Persistence of strict initial inequalities.}
On a compact projection domain $D$ (possibly the whole closed reference manifold), we consider finitely many inequalities $\mathscr F_\alpha(q)>0$ on a compact subset of $D$. Their left-hand sides are locally Lipschitz functions of the initial \STabLe\ variables and finitely many of their derivatives. They include the wall heights $w_A\cdot\va$. We take the Sobolev index $m$ large enough for reconstruction, including the lapse, and evaluation of these expressions to be locally Lipschitz into $C^0$. We take the maximum over components and the supremum over this compact set. For the exact vacuum data of~\autoref{sec:initial-vacuum}, $\Phi(q_0)=0$. Other geometries require a separate choice of seed.

\begin{lemma}[Persistence of strict initial inequalities under projection]\label{prop:projection-margins}
Let $\mathcal U$ be the open domain of a continuous constraint projection as in~\autoref{def:projected-measure}. Take $q_0\in\mathcal U\cap\operatorname{supp}\pibf_{\rm seed}$, with support taken in the topology of the seed space in which the projection is continuous. Suppose that for some $\eta>0$ one has
\be
\min_\alpha\inf_x\mathscr F_\alpha(q_0)(x)\geq2 \eta,
\qquad
C_m C_{\mathscr F} \|\Phi(q_0)\|_{\mathcal Y^m}<\eta,
\ee
where $C_m$ is the constant in the constraint correction estimate~\eqref{eq:projection-error} and $C_{\mathscr F}$ is a Lipschitz constant for the expressions on a neighborhood containing $q_0$ and its projection. Then one has
\be
\pibf_{\rm constr} \bigl(\{q:\min_\alpha\inf_x\mathscr F_\alpha(q)(x)>\eta\} \bigr)>0.
\ee
For the fixed-radius Gevrey projection $\operatorname{Sol}_r$ on $\mathcal U_r$, use the corresponding support topology and replace the correction bound by $C C_{\mathscr F}\|\Phi(q_0)\|_{s,r_1;D}$ in~\eqref{eq:projection-Gevrey-defect}, or by the bound at $r_2$ in~\eqref{eq:projection-boundary-Gevrey-defect} below for the boundary construction. The Lipschitz constant is taken at the smaller output radius on the region of evaluation, as in~\autoref{prop:projection-Gevrey-lapse}.
\end{lemma}
\begin{proof}
By the estimate for the correction and the Lipschitz bound, we obtain
\be
\|\mathscr F(\operatorname{Sol}(q_0)) - \mathscr F(q_0)\|_{C^0}
\leq C_{\mathscr F}C_m\|\Phi(q_0)\|_{\mathcal Y^m}<\eta.
\ee
Thus $\mathscr F_\alpha(\operatorname{Sol}(q_0))>\eta$ uniformly. By continuity the preimage of this strict bound contains an open neighborhood of $q_0$ in $\mathcal U$. This neighborhood has positive seed probability, which remains positive after conditioning on $\mathcal U$ in~\eqref{eq:projection-pushforward}. The same proof applies with the indicated Gevrey norms.
\end{proof}

\paragraph{Choice of the initial scales.}
We project on a single domain $D$ and restrict the resulting tensors to the initial balls. Separate projections could give different tensors on overlaps. We fix a smaller closed ball of centers in the interior of $D$ and a larger compact region inside $D$ containing all the prescribed initial balls, including their doubles for~\autoref{prop:angular-increment-comparison} below, with room for a cutoff inside $D$. We use the following bound on this region, where $P$ denotes the matrix of the frame change.
\bel{eq:unscaled-start}
 \big\|(\vS,\vT,L^{-1}\va,\vb,P-\Id,P^{-1}-\Id)(t_0)\big\|_{G^\infty_{s,R_0}}\leq C_0 .
\ee

\begin{proposition}[Initial vacuum data with rolling margins on a common region]\label{cor:common-start}
Fix $1<s_{\rm seed}<s<2$. Choose the frame, the initial family and the rates as follows.
\bei
\item For $4\leq n\leq9$ use~\autoref{prop:balanced-initial} with~\eqref{eq:single-ridge-law}--\eqref{eq:common-switching}.
\item For $n=3$ use~\autoref{prop:three-start} below with either of the two thicknesses specified there.
\eei
One can fix $c_{\rm comp}>0$ sufficiently small and $R_0,C_0,c_0>0$ before choosing $L$. For every sufficiently large $L$ one can then choose a local projection and a Gaussian seed law as in~\autoref{thm:projection-random-Gevrey} at order $s_{\rm seed}$. With positive probability one projected datum satisfies~\eqref{eq:unscaled-start}, the initial Kasner condition~\eqref{eq:initial-kasner-cut} and the rolling margins~\eqref{eq:rolling-strengthened} with $\vartheta=1/2$ throughout the common region. There $\va(t_0)/L$ lies in a fixed compact subset of the timelike chamber interior, $|C_A|>c_0$ for every dominant wall and $\vb$ is future timelike. More precisely, the initial comparisons~\eqref{eq:balanced-scales} hold with
\be
 \rho_0\asymp L,\qquad 2+t_0\asymp L^2,\qquad
 \vbtot(t_0)\asymp L^{-1},\qquad 1/4<Y(t_0)<3/4 .
\ee
For $n=3$ one can also impose the transverse bounds~\eqref{eq:three-transverse-start}.
\end{proposition}
\phantomsection\label{rates:use:21369}

\begin{proof}
\noindent{\bf 1.} \emph{Margins at the exact datum.}
For $4\leq n\leq9$ we take $f(u)=u$ in~\autoref{prop:balanced-initial}, and for $n=3$ we take the arc of~\autoref{prop:three-start} below. The uniform bounds in these propositions allow us to decrease $R_0,c_0$ and increase $C_0$ to leave strict margins. We likewise leave strict margins in the comparisons~\eqref{eq:three-transverse-start}. We take $L$ sufficiently large for the rate comparisons and the prescribed doubled balls to fit inside the chosen region.

\vskip.2cm
\noindent{\bf 2.} \emph{A common radius after projection.}
We now fix $L$. We apply~\autoref{thm:projection-Gevrey-boundary} at order $s_{\rm seed}$ to the exact center on the ball. We restrict the independent perturbations from a flat torus containing the ball, using spectral radius $0<\rho<R_{\mathrm{cov}}^{1/s_{\rm seed}}/2$. By~\autoref{prop:projection-gevrey-metric} below this controls a positive coordinate radius, which we can decrease to meet the hypotheses of~\autoref{thm:projection-random-Gevrey}. The projection fixes the center. By~\autoref{prop:projection-Gevrey-lapse}, reconstruction is continuous at the same order at some radius $r_L>0$.
For any reconstructed component $U$ in~\eqref{eq:unscaled-start}, let $\Delta U$ denote its difference from the exact value. By continuity of the projection and the Lipschitz estimate for reconstruction, its order-$s_{\rm seed}$ norm at a possibly smaller $r_L$ tends to zero with the seed perturbation. Passing to the fixed analytic frame and decreasing $r_L$ to allow for spatial differentiation, we obtain
\bel{eq:common-start-gap}
 \|\Delta U\|_{G^\infty_{s,R_0}}
 \leq C_L\|\Delta U\|_{s_{\rm seed},r_L;D},
 \qquad C_L=C\sum_{j\geq0}\frac{(C R_0/r_L)^j}{(j!)^{s-s_{\rm seed}}}<\infty .
\ee
Indeed the frame change and the number of ordered derivatives cost at most an exponential in $j$ after this radius reduction. The strict gap in the orders absorbs this cost. The neighborhood can now be chosen small enough to preserve even the exponentially small timelike margin at this fixed $L$. It has positive probability by~\autoref{prop:truncation-proba} and independence. Neither this probability nor $r_L$ needs a uniform lower bound. This choice of sampling order uses the freedom to choose the law in~\autoref{thm:BKL-fraction}.
\end{proof}

\paragraph{Conditioning on the initial event.}
Let $\mathbb P_0$ be the unconditioned seed law and $E_L$ the event that the seed belongs to the projection neighborhood and its projection satisfies all the preceding bounds on the common region. We may restrict $E_L$ further to a smaller open neighborhood of the exact datum. We set
\be
 p_L=\mathbb P_0(E_L)>0,\qquad
 \pibf_L=(\operatorname{Sol}_r)_*\bigl(\mathbb P_0(\,\cdot\mid E_L)\bigr).
\ee
This single normalization includes the restriction in~\eqref{eq:projection-pushforward}. We sample the center independently with normalized reference volume $\nu$ on the ball of centers. Since $E_L$ is independent of this choice, the joint law is $\pibf_L\times\nu$. In contrast, the subsequent separation condition on the reference line
\bel{eq:central-ridge}
 \frac{(w_A+w_B)\cdot\va(t,x_*)}{2}\geq 2\fsub\big(\vatot(t,x_*)\big),
 \qquad A\ne B,\quad t_0\leq t<t_{\rm f} .
\ee
depends on both the datum and the center. The factor two leaves room to transfer the bound to the ball by spatial oscillation, as in~\autoref{thm:cusp-closure}.

\paragraph{Reference measure of the centers.}
For a measurable event $E$ concerning a projected datum and a center, Fubini's theorem gives
\be
 \int \nu\{x_*:(q,x_*)\in E\}\,d\pibf_L(q)
 =(\pibf_L\times\nu)(E).
\ee
Since the fraction lies in $[0,1]$, positive joint mass is equivalent to positive probability of a positive fraction of centers for one datum. We keep the original mass of every subsequent restriction to surviving histories.

\subsection{Variations of the initial Kasner direction}
\label{subsec:angular-rank}
We first vary the exact vacuum data and then realize the same rank using finitely many coordinates of the Gaussian perturbation.

\begin{lemma}[Variations of the initial Kasner direction tangent to the constraints]\label{lem:martre-rank}
For the exact data of~\autoref{cor:common-start} at large fixed $L$, the differential of $\vb/\vbtot$ along the Kasner family has rank $n-2$ at every center. For $4\leq n\leq9$ one varies $p$ on a compact patch with $|p_1-p_2|$ bounded below and $f(u)=u$. For $n=3$ one translates the regular Kasner arc in its parameter. At each exact datum one can realize this rank after projection by the same $n-2$ finite Fourier directions for all centers.
\end{lemma}
\begin{proof}
\noindent{\bf 1.} \emph{Variations along the exact vacuum families.}
For $4\leq n\leq9$ the initial velocity in frame components is constant in space. We vary $p$ along a curve with parameter $\tau$ keeping the initial position, frame and shears fixed. Writing a dot for this derivative, we have $\sum_i\dot p_i=\sum_i p_i\dot p_i=0$. With $\Delta_p=\lambda(p_1-p_2)/L$, differentiation of $\lambda$ and of the small root of $z^2+\Delta_p z+H/2=0$ at fixed $H$ gives
\bse
\be
 \dot\lambda=2\lambda^2\sum_i i\dot p_i,\qquad
 \dot z=-\frac{z\dot\Delta_p}{2z+\Delta_p}=\Obig(Le^{-2L}|\dot p|).
\ee
Indeed $|2z+\Delta_p|\asymp L^{-1}$ and $|\dot\Delta_p|\lesssim|\dot p|/L$. As $\vbtot=\lambda/L$, we obtain
\be
 \frac{d}{d\tau}\Big(\frac{\vb}{\vbtot}\Big)
 =\dot p+L\frac{d}{d\tau}\Big(\frac z\lambda\Big)(\varepsilon_1-\varepsilon_2)
 =\dot p+\Obig(L^2e^{-2L}|\dot p|),
\ee
\ese
uniformly on the patch. In particular these variations have rank $n-2$.
In dimension $n=3$ we replace $p(u)$ by $p(u+\tau)$ in~\autoref{prop:three-start} below, keeping $\kappa$ fixed and recomputing $\lambda$ and $\vS_1{}^2$. The root estimate holds on a fixed complex neighborhood in both variables. Differentiating at $\tau=0$ gives $\del_\tau(\vb/\vbtot)=\del_u p+\Obig(L^2e^{-L})$. Since $|\del_u p|$ is bounded below, the rank is one throughout the ball. This parameter derivative is distinct from the spatial derivative in~\eqref{eq:three-transverse-start}.

\vskip.2cm
\noindent{\bf 2.} \emph{Realization by finite Fourier directions.}
For the torus construction of~\autoref{cor:common-start}, the tangent pairs of tensors $(g,\vK)$ in fixed coordinates are analytic on a neighborhood of the ball and, for $n\geq4$, polynomial in the coordinates. They extend to periodic Gevrey tensors of any order strictly between $1$ and $s_{\rm seed}$ by multiplication by a cutoff equal to one on the ball. Their Fourier sums converge in the input norm of~\autoref{thm:projection-Gevrey-boundary}. Indeed their Fourier coefficients decay as $C e^{-c|k|^{1/s'}}$ for the chosen order $s'<s_{\rm seed}$, by integration by parts and optimization in the number of derivatives, whereas the norm of a mode grows at most as $C e^{C|k|^{1/s_{\rm seed}}}$ by the factorial weights. All modes have positive variance.

In~\eqref{eq:projection-boundary-source} the extensions are bounded linear maps. The constraint expressions are smooth into a smaller radius by the product estimates. The Sobolev implicit equation with this prescribed source therefore gives a continuous differential into $\mathcal X^m$, hence into continuous reconstructed velocities. Since the projection fixes the exact curve, its differential fixes the tangent tensor pairs. The finite Fourier approximations of a basis of these pairs preserve the rank by compactness of the region of centers. Orthogonalizing their span in standardized Gaussian coordinates preserves both the rank and the Gaussian law.
\end{proof}

\subsection{An initial law with bounded angular density}
\paragraph{Coordinates on the sphere of directions.}
For $4\leq n\leq9$ let $P=(1,\ldots,n)/c_n$ be the future unit timelike vector of the balanced family. Since $G(p,p)=0$ and $p_{\rm tot}=1$, the direction at $P$ of the null Kasner velocity and its inverse are given by
\be
 \omega=\frac{p}{-G(P,p)}-P,\qquad
 p=\frac{P+\omega}{(P+\omega)_{\rm tot}} .
\ee
The direction belongs to the unit sphere $S_P$ of $P^\perp$ for $G$. On compact patches these maps have bounded Jacobians in both directions. For the actual initial velocity we use the unit direction $\omega_0$ of $\vb+G(P,\vb)P$ as in~\autoref{prop:unfolded-cap}. We measure its distribution with respect to spherical area.
For a fixed Hamiltonian the regular energy level has dimension $2n-1$ and a transverse crossing section has dimension $2n-2$. A family parametrized by $n-2$ angles alone can therefore be singular for the crossing measure. Using the full flux would require conditional density estimates in the remaining directions as well as control of the evolving coefficients $C_A$ and spatial derivative terms. We estimate the angular distribution directly. The Liouville volume used later for geodesic observers measures initial positions and momenta on a given spacetime.

\paragraph{Mixture of local projections.}
Each sample uses one projection for all centers. We can mix the resulting laws since positivity for the mixture gives positivity for at least one component. The cost of returning to that component's original seed law need not be uniform in $L$.
\begin{proposition}[A mixture of initial laws with uniformly bounded angular density]\label{lem:angular-patch-law}
Let $4\leq n\leq9$. Fix the region, rates and orders of~\autoref{cor:common-start}. For every sufficiently large $L$ one can choose finitely many projections on this region and a probability law
\be
 \pibf_{\rm mix}=\sum_i \pi_i(\operatorname{Sol}_i)_*Q_i,\qquad
 Q_i\ll\mathbb P_{0,i}(\,\cdot\mid E_{L,i}),\qquad
 \pi_i>0,\quad\sum_i\pi_i=1 ,
\ee
where $Q_i$ is a seed law and $E_{L,i}$ is the initial event for the corresponding Gaussian law and projection. The projected data satisfy the bounds of~\autoref{cor:common-start}, $|\va(t_0)-\rho_0 P|\leq1$ and $|\rho_0-c_nL|\leq1$ on the common region. For every center the same mixture gives $\omega_0$ a density bounded independently of $L$ and the center on a fixed angular patch. The center is sampled independently with law $\nu$.
\end{proposition}
\begin{proof}
\noindent{\bf 1.} \emph{A fixed cube of effective directions.}
For $f(u)=u$ we have $\va(t_0)=c_nLP$ and $\rho_0=c_nL$. By~\autoref{lem:martre-rank}, normalizing the projected velocity gives convergence in $C^1$ to the direction map above, uniformly on a compact patch with $|p_1-p_2|$ bounded below. In the limiting coordinates the map is therefore close to the identity on a closed cube. Its image contains a fixed smaller concentric cube $Q$ for large $L$. Indeed, subtracting the displacement from any target in $Q$ gives a contraction of the larger cube into itself. We parametrize the exact family by its effective angular coordinates $\theta\in Q$, common to all centers. The inverse differential is uniformly bounded.

\vskip.2cm
\noindent{\bf 2.} \emph{Finite Fourier translations.}
At fixed $L$ we center a local projection at each exact datum. It fixes nearby exact data. Shrinking each neighborhood leaves strict margins for all the initial inequalities, including the two alignment bounds. A finite subcover of $Q$ has a positive Lebesgue number. We subdivide $Q$ into equal cubes of side $l$ and smaller diameter than this number, assigning each to one neighborhood and ignoring their null boundaries.

On each cube we approximate the difference between the exact tensor pair $(g,\vK)$ and the local projection center, together with its first parameter derivatives, by finite Fourier sums. Indeed the frame and coframe for $f(u)=u$ are polynomial and the frame components are spatially constant. We can thus extend and approximate a fixed finite basis of tensor pairs as in~\autoref{lem:martre-rank}. We add the resulting translation to the center and to an independent centered Gaussian perturbation restricted to a small ball of positive mass. {We take the noise small in the fixed input Gevrey norm, independently of $\theta$. A sufficiently small spectral ball suffices by~\autoref{thm:projection-random-Gevrey}. We justify the approximation of the projected fields and their first parameter derivatives in the norm needed in~\autoref{prop:angular-increment-comparison} below.

At fixed $L$ the projection of~\autoref{thm:projection-Gevrey-boundary} is analytic from this input space into $\mathcal X^m$. Take $m$ large enough for reconstruction in $C^0$. After shrinking the charts about the compact family, the second differential of each reconstructed field into $C^0$ is bounded. Multiply the field by a fixed Gevrey cutoff of order $s_{\rm seed}$ supported in the interior of the projection domain and equal to one on the observation region. By~\autoref{cor:common-start} its Fourier coefficients are bounded by $C_L\exp(-c_L |k|^{1/s_{\rm seed}})$. In each unit direction of the input space take a difference quotient with step $h=h_L\exp(-c_L |k|^{1/s_{\rm seed}}/2)$, with $h_L>0$ small enough to stay in the chart. The quotient is bounded by $2C_L\exp(-c_L|k|^{1/s_{\rm seed}})/h$ and the Taylor error by $C_Lh$. Thus the Fourier series of the differential converges in operator norm into $G^\infty_{s,R_0/2}$ by the strict gap in~\eqref{eq:common-start-gap}. This proves continuous differentiability into that space for all the initial fields, including the inverse frame.

We first fix $l$, then choose the Fourier approximation and the noise on each cube. Since the projection fixes the exact family, the resulting fields are arbitrarily close to it in $C^1$ with respect to $\theta$ in this last norm. We keep all seeds in $E_{L,i}$ and the error of the angular map from the identity below $l/8$ in value and $1/2$ in differential, uniformly in the center.}

\vskip.2cm
\noindent{\bf 3.} \emph{Absolute continuity and the density bound.}
For fixed $\theta$ the translation acts on finitely many modes of positive variance. Their Gaussian density is everywhere positive, so translating the restricted noise gives a law absolutely continuous with respect to the original Gaussian. Restriction to the spatial domain and averaging over the uniform parameter on the cube preserve absolute continuity. Since the resulting seed law is supported on $E_{L,i}$, this gives the claimed comparison with the conditioned law.

For fixed noise and center, integration of the differential error along segments bounds the angular separation below by half the parameter distance. The inverse Jacobian is at most $2^{n-2}$. The weight $\pi_i=l^{n-2}/|Q|$ cancels the factor $l^{-(n-2)}$ in the parameter density. The images lie in enlarged cubes of bounded overlap, and conversion to spherical area costs a fixed factor. Summing and averaging over the noises proves the uniform bound. A positive event for the mixture thus has positive probability for at least one original conditioned projection and hence positive mass before conditioning in that component.
\end{proof}

\subsection{Angular concentration before the first failure}
\label{sec:angular-distribution}
\paragraph{The distribution at a reached radius.}
Here $D$ denotes a radial scale. On each shell $[D,2D)$, $D=2^jcL$, $j\geq0$, we use the direction $\omega_D$ of~\autoref{prop:unfolded-cap} at the first radius reached before or at the first failure, including the trace at contact. For $c_n/2<c<c_n$ the first shell is common to the mixture and we use $t_0$ there. The hitting times are measurable by continuity and strict increase of $\rho$ up to stopping. We push forward only the joint mass reaching the shell, without dividing by its surviving mass. For this subprobability $\nu_D$ we recall the cap bound used in~\eqref{eq:cone-at-cap-resolution}. We set
\be
 M_D(r)=\sup_{\omega\in S_P}\frac{\nu_D(B_{\rm sph}(\omega,r))}{r^{n-2}},
 \qquad 0<r\leq1 .
\ee
The initial density bound controls this quotient at the start. At later radii we need a comparison along the evolution.

\paragraph{Comparison of two histories.}
Fix the center and the noises of all components. In $P^\perp$ we write $\omega_D=\omega_0+\sum_j\Delta_j$, using successive increments up to the shell in question, including the initial increment if needed. For two histories reaching that shell the triangle inequality gives
\be
 \sum_j|\Delta_j-\widetilde\Delta_j|\leq\eta|\omega_0-\widetilde\omega_0|
 \quad\Longrightarrow\quad
 |\omega_D-\widetilde\omega_D|\geq(1-\eta)|\omega_0-\widetilde\omega_0|,
 \qquad 0\leq\eta<1 .
\ee
For a cap of radius $r$ the inverse image then has initial chordal diameter at most $2r/(1-\eta)$. It suffices to check the premise for pairs farther apart than this. The comparison must include pairs with different reflection sequences.

As in~\autoref{prop:angular-increment-comparison} below we may use the middle halves of the cubes with weights unchanged, multiplying the parameter density by at most $2^{n-2}$.
\bei
\item In a single middle half the initial separation follows by integrating the differential error on the parameter segment.
\item In different middle halves the parameters are at least $l/2$ apart, so the two errors of size less than $l/8$ leave at least half the separation in coordinates.
\eei
Consequently the cap preimage has diameter $\lesssim r/(1-\eta)$ in the single cube $Q$. The parameter density is bounded there even after fixing all noises. Integrating over the noises and center gives $M_D(r)\lesssim(1-\eta)^{2-n}$. A differential estimate on separate branches would require a bound on their weighted multiplicity, since a segment between surviving parameters may cross a stopped trajectory.

\paragraph{Angular resolution of the comparison.}
By~\eqref{eq:cone-at-cap-resolution}, spreading each direction uniformly over its cap of radius $r=\epsilon\min(1,L/D)$ gives a smoothed density bounded by $C_n M_D(r)$. Before folding the angular differential has norm at most $C\max(1,D/L)$, and folding does not increase distance. Thus the displacement costs at most $C\epsilon$. We take $\epsilon=D^{-\chi}$ for a power comparison of that accuracy, $\epsilon=(\log D)^{-\beta}$ for~\autoref{prop:log-band-angular} below and $\epsilon=1$ for excursions.

\subsection{First contacts measured on Gaussian slices}
\label{sec:seed-slices}
\paragraph{The measure after initial conditioning.}
For a single Gaussian component we can instead estimate contact by varying one standardized coordinate $\theta$, after an orthogonal change of finitely many coordinates if needed. Let $\xi$ collect the remaining coordinates and the center, with joint law $\mu_{\rm aux}$ before conditioning. By independence and~\eqref{eq:projection-pushforward}, for any nonnegative measurable $F$ we have
\bel{eq:conditional-seed-slice}
\aligned
 \int F\,d(\pibf_L\times\nu)
 &=\int\!\!\int F\bigl(\operatorname{Sol}_r(q_{\rm seed}(\theta,\xi)),x_*\bigr)
 f_L(\theta,\xi)\,d\theta\,d\mu_{\rm aux}(\xi),\\
 f_L(\theta,\xi)&=\frac{\mathbf 1_{E_L}(\theta,\xi)e^{-\theta^2/2}}{p_L\sqrt{2\pi}} .
\endaligned
\ee
This is the joint density after the initial conditioning. Its integral in $\theta$ need not be one at fixed $\xi$. We set the integrand to zero outside $E_L$. Each later restriction contributes an indicator. The denominator remains $p_L$ even when the sequence of walls depends on $\theta$. For the mixture one must also include the component weights and the densities relative to the conditioned seed laws. A quantitative separation bound in a Gevrey norm must be converted to the chosen standardized coordinate, including the cost of this normalization.

\begin{lemma}[Measure of contact sets on Gaussian slices]\label{lem:martre-contact}
For almost every $\xi$ let $I_j(\xi)$ be a countable measurable family of intervals. Suppose the measurable contact event on each interval requires a measurable height $F_j$ to belong to a window of width $\ell_j$ fixed for that $j$ and $\xi$. Assume that the widths and the positive lower bounds $\kappa_j$ depend measurably on $\xi$ and that
\bse
\be
 |F_j(\theta)-F_j(\widetilde\theta)|\geq\kappa_j|\theta-\widetilde\theta|,
 \qquad \theta,\widetilde\theta\in I_j(\xi).
\ee
Under~\eqref{eq:conditional-seed-slice} the probability of their union is at most
\be
 \int\sum_j\frac{\ell_j}{\kappa_j}
 \operatorname*{ess\,sup}_{\theta\in I_j(\xi)}f_L(\theta,\xi)\,d\mu_{\rm aux}(\xi).
\ee
\ese
\end{lemma}
\begin{proof}
At fixed $\xi$ each preimage has diameter at most $\ell_j/\kappa_j$. We multiply by the essential supremum of the density on that interval, sum over $j$ and integrate by Tonelli's theorem.
\end{proof}

{\paragraph{Variation at fixed angle in dimension $3$.}
Use the two initial parameters $(\theta,\eta)$ of~\eqref{eq:elephant-joint-initial}, with center, parameter cell and noise fixed. On a regular branch let $\varphi(\theta,\eta)$ be a $C^1$ angular coordinate of the direction at a reached radial level. Write $Z=F(r_i,x_*)$ for the outgoing coefficient~\eqref{eq:lamantin-outgoing} at a completed exit and $V_\lambda=(\partial_\lambda F)(r_i,x_*)$ for its variation at fixed time, $\lambda=\theta,\eta$. Under~\autoref{lem:lamantin-displacement} below for both variations, with $J_L$ bounding both initial sizes, the chain rule gives
\bel{eq:angle-output-jacobian}
 \bigl|\det D_{(\theta,\eta)}(\varphi,Z)
       -(\partial_\theta\varphi\,V_\eta-\partial_\eta\varphi\,V_\theta)\bigr|
 \lesssim |D\varphi|\,J_L e^{-c(2+r_i)^{1/6}} .
\ee
Indeed the omitted determinant has second row $\del_tF(r_i,x_*)D r_i$, estimated in~\eqref{eq:lamantin-cut-variation}. Where $\partial_\theta\varphi\ne0$, division of the determinant by $\partial_\theta\varphi$ gives the derivative of $Z$ in $\eta$ at fixed $\varphi$. In particular no division by $Z$ occurs.

On each injective chart with nonzero determinant the density in $(\varphi,Z)$ is the initial parameter density divided by the absolute determinant. Restrict to the first selected exit on each history before summing over inverse images. This gives the two-parameter version of the change of variables in~\autoref{prop:lamantin-level-mass} below. The mass where the determinant is small must be estimated separately, and the density retains the original weight of each cell.\par}

\paragraph{A sufficient condition for nonlinear separation.}
The finite-contact comparison in~\autoref{prop:linear-finite-contact} places the frozen minimum in $H<m_{\Delta t}\leq H+\delta$ for contacts missed by the frozen trajectory, provided $\delta$ bounds the right-hand side of~\eqref{eq:pair-height-comparison} up to contact. For a varying threshold we apply~\autoref{lem:martre-contact} to the difference from the threshold. A derivative with constant sign and magnitude at least $\kappa_j$ gives the separation estimate by integration. For a minimum over time the same argument applies if the signed bound holds at every time on a common compact interval for the entire parameter segment, as in~\autoref{prop:linear-transverse-finite-passage}. It does not compare minima over different stopping intervals. For $4\leq n\leq9$ the angular argument in~\autoref{prop:angular-increment-comparison} below compares differences of increments across reflection sequences instead.
{For the prepared laws in dimensions $4\leq n\leq9$ we can compare two directions directly. At fixed center and fixed noises the initial angular distance bounds the distance between the two parameters from below, up to a uniform constant. By~\eqref{eq:angular-increment-pair} the sum of the changes in that lower bound tends to zero as $L$ increases. We use this argument on the set of parameters reaching the same radial level, keeping their original mass. It applies even when the reflection sequences differ.}

\subsection{A criterion for the selection of rolling centers}
\label{sec:proba-ridges}
\paragraph{The initial law and the first failures.}
We choose the law once, before observing any return. {We use one projected law $\pibf_L$ or a mixture as in~\autoref{lem:angular-patch-law} for $4\leq n\leq9$ and~\autoref{prop:elephant-joint-law} below for $n=3$. The independent center has law $\nu$.} For each pair we record the first of the following failures, breaking ties in a fixed order.
\bei
\item First contact with the ridge threshold in~\eqref{eq:central-ridge}, with the chosen power or logarithmic thickness.
\item Loss of the position bound~\eqref{eq:position-growth} during a cusp excursion.
\item Loss of the required lower bound on a dominant wall coefficient.
\item Failure of a relative velocity estimate for the solution or a required variation.
\item A finite endpoint without continuation, even if none of the preceding failures has occurred.
\eei
We also test compression and the incoming sign unless they follow up to the other first failures. Indeed, for~\eqref{eq:balanced-scales} with small $c_{\rm comp}$, the radial bounds of~\autoref{prop:ann-radial}, uniform polynomial bounds on $C_A$ and the passage estimates of~\autoref{prop:finite-passage} under the rate hypotheses of~\autoref{prop:strict-compression} and~\autoref{cor:uniform-entry} give strict compression and the incoming sign, including at an interrupted passage. We drop any other test only after proving that it cannot fail first. For $4\leq n\leq9$ we use~\autoref{thm:cusp-closure} for this purpose in~\autoref{sec:observer-selection} below. {For $n=3$ we keep the separate test on the coupled coefficients. In~\eqref{eq:lamantin-three-stops} we also stop when the count reaches the limit up to which the comparison paths are controlled.}

\paragraph{Relative velocities at the beginning of a Kasner interval.}
\label{sec:selection-speeds}
At the entrance of wall $A$ we evaluate the ratios for that wall at the preceding Kasner time $t_{2q}$ on the whole ball $\Mcal_{t_{2q}}$, at the pointwise radius $R_\infty(t_{2q})$ through order $\Kmax(t_{2q})-1$. We count a failure at the entrance if $\inf_{\Mcal_{t_{2q}}}|w_A\cdot\vb(t_{2q})|=0$ or if~\eqref{eq:incoming-log-speed} fails. For linear stability we also test~\eqref{eq:incoming-linear-speed} on the required normalized variations. This convention covers an interrupted bounce. Before an entrance is observed we use the free evolution and the independent continuation criterion, without assuming that the entrance will occur.
\paragraph{Small denominators and transverse variations.}
The estimate~\eqref{eq:uniform-entry} controls the scalar denominator before any drop in height. To use it on the whole initial ball of the epoch we compare the spatial oscillation with this lower bound as in~\eqref{eq:normal-velocity-on-initial-ball}. In~\eqref{eq:rolling-relative-velocity} only the transverse component incurs the inverse speed. The scalar estimate leaves the size of that component to be controlled.

\paragraph{From the joint law to a fraction of centers.}
We require both implications of~\autoref{subsec:common-bootstrap} up to first failure and use the continuation criterion of~\autoref{subsec:exit-closure} also when $n=3$. For ridge contacts the occupation criteria of~\autoref{prop:ridge-two-height} and~\autoref{cor:three-ridge} below require their respective distribution bounds. We partition the observation times into successive half-open intervals. For one Gaussian component let $B_j$ consist of pairs of seeds in $E_L$ and centers first lost in interval $j$. For continuous tests on regular domains, local continuous dependence and evaluation on compact time intervals give measurable first contacts by taking extrema over dense countable sets. We test the successive finite orders separately, including the prescribed traces at changes of order and at entrances. For a continuous family of normalized variations on a separable parameter space we take the supremum over a countable dense subset. In general we require measurability of the tests, including any endpoint event.

Since the $B_j$ are disjoint, a conditional loss at most $1-\varepsilon$ means exactly
\be
 \sum_j(\mathbb P_0\times\nu)(B_j)\leq(1-\varepsilon)p_L .
\ee
An absolute loss tending to zero need not suffice if $p_L$ tends to zero faster. For the mixture we work directly with $\pibf_{\rm mix}\times\nu$. This argument selects spatial centers. A single momentum per center would give zero Liouville volume, so geodesic observers require the additional argument of~\autoref{subsec:finite-liouville} below.
\begin{proposition}[Selection of a positive fraction of centers from a bound on first failures]\label{prop:positive-centers}
At fixed $L$ let the measurable first failures have total mass at most $1-\varepsilon$, $\varepsilon>0$, under $\pibf_L\times\nu$ or $\pibf_{\rm mix}\times\nu$. Suppose that the remaining histories satisfy the hypotheses for nonlinear continuation in~\autoref{subsec:exit-closure}. Let $f(q)$ be the $\nu$-fraction of surviving centers for the projected datum $q$. For $0<\alpha<\varepsilon$ one has $f>\alpha$ with probability at least $(\varepsilon-\alpha)/(1-\alpha)$ under the chosen data law. {If the assumed bound holds under a single conditioned law $\pibf_L\times\nu$, the unconditioned probability of seeds in $E_L$ with this property is at least $p_L(\varepsilon-\alpha)/(1-\alpha)$. For a mixture the conclusion for at least one original conditioned law is positivity.}
\end{proposition}
We use the same law at every return. Continuation at a finite endpoint is a separate requirement.
\begin{proof}
For the chosen law, Fubini's theorem and $0\leq f\leq1$ give $\varepsilon\leq\mathbb E f\leq\alpha+(1-\alpha)\mathbb P(f>\alpha)$. For one Gaussian component we multiply by the initial probability $p_L$. For the mixture, positivity transfers to at least one original conditioned projection by absolute continuity. No independence of successive returns is used.
\end{proof}

We estimate the geometric losses in~\autoref{sec:ridge-probability}. We then apply~\autoref{prop:positive-centers} for $4\leq n\leq9$ in~\autoref{sec:observer-selection} and study the additional losses due to the two coupled wall coefficients for $n=3$ in~\autoref{sec:three-product}.

\section{Probability of ridge contacts and large cusp excursions}
\label{sec:ridge-probability}
We now estimate the loss of spatial centers caused by first contact with a ridge or by a large excursion to a cusp, for the initial laws constructed in~\autoref{sec:initial-rolling-probability}. We first give criteria involving the distribution of positions, or of two wall heights, by estimating the time spent near a ridge. The occupation estimate in dimension $3$ differs from that in higher dimensions because two walls meet at an ideal vertex. For the mixture used in~\autoref{sec:observer-selection} below we instead compare the Einstein evolution with folded hyperbolic geodesics. We derive probability bounds at the angular resolution associated with power-law and logarithmic thresholds. The remaining step is to bound the concentration of the unfolded directions of the Einstein developments, even when their sequences of reflections differ. This is the purpose of~\autoref{prop:angular-increment-comparison} below.

\subsection{Occupation estimates near ridges}
\label{subsec:probability-avoiding-ridges}

\paragraph{The stopping rule and the distribution of positions.}
In the solid billiard, each reflection fixes its impact point. If $U_q$ is the product of the preceding reflections, the position is $U_q(\va_0+(t-t_0)\vb_0)$. Hence all trajectories with this product can be compared with the same pulled-back target. In the gravitational billiard the errors are transported by the successive partial products, not just by the final product $U_q$. The method developed in the last subsection avoids counting the separate images by comparing the increments of the corrected unfolded directions.

We take the joint probability $\mathbb P$ of the conditioned data and centers of~\autoref{subsec:common-observers}. On the reference line labelled $x_*$ we write $d=\rho$ and $p=\va/d$ for the radial variable and the normalized position. We recall from~\eqref{eq:ridge-band} that $m(p)$ is the least half sum of two distinct wall heights, $h(d,p)=\fsub(dp_{\rm tot})/d$, and $\mathcal B_d$ is the band $2h\leq m\leq3h$. We follow each solution on its pointed domain as long as its normalized position remains in the closed chamber, the radius increases strictly, and the hyperbolic speed bound~\eqref{eq:rolling-hyperbolic-speed} holds. We also impose the remaining rolling and continuation tests of~\autoref{sec:proba-ridges}, or the specified competing tests in the conditional criteria below. All stopping rules are measurable; only endpoints at which the continuous trajectory is defined are included. Let $\sigma$ be the first observed time at which

\bel{eq:first-central-ridge}
 \min_{A\ne B}\frac{(w_A+w_B)\cdot\va(t,x_*)}{2}
 =2\fsub\big(\vatot(t,x_*)\big).
\ee

We count contact at an included endpoint even when a competing test reaches its threshold there. We set $\sigma=+\infty$ when no such contact is observed, in particular when observation stops first for another reason. This convention does not imply continuation of that solution beyond its stopping time. Initially the left-hand side is of order $L$ and the right-hand side is $o(L)$ for either choice in~\eqref{eq:single-ridge-law}. We begin with the square-root choice, for which the latter is of order $\sqrt L$.

Up to stopping, the position is a measurable function of the data and the center by local continuous dependence. For continuous paths on a compact regular interval, the first crossing of the threshold is measurable, {by taking the infimum of the continuous gap in~\eqref{eq:first-central-ridge} over a countable dense set in each closed time interval. This infimum equals the minimum on the interval, also for tangential contact.} We exhaust the regular observation interval by compact subintervals, treating an included terminal point separately. We write $d_*$ for the supremum of the radial values reached before contact or a competing stop, whichever comes first. At each radial value $d$ we define the sub-probability measure

\bel{eq:stopped-positions}
 \mu_d(E)=\mathbb P\big(\rho_0\leq d<d_*,\ \va^{\text{unit}}(d)\in E\big),
\ee
where $\va^{\text{unit}}(d)$ is evaluated at the unique time when the radius on the reference line reaches $d$. This evaluation is measurable by continuity and strict monotonicity. A terminal radius contributes no mass to integration with respect to $d(\log d)$. For the angular measures $\nu_D$ of~\autoref{sec:angular-distribution}, we include every history observed at some $d\in[D,2D)$, including contact at the first radius $d=D$ of a shell. We never divide either measure by the surviving mass. We fix $c>0$, independent of $L$, such that $\rho_0\geq cL$ on the initial event.

\paragraph{Occupation of the ridge band.}
A history reaching the threshold $m=2h$ must traverse the band from $m=3h$. The time spent during this last passage gives an estimate in terms of the distribution of positions without any assumption of a density on the entire hyperboloid.

\begin{proposition}[An occupation estimate for first ridge contacts]\label{prop:ridge-occupation}
For the common initial law of~\autoref{cor:common-start}, suppose that $4\leq n\leq9$ and use the square-root threshold in~\eqref{eq:single-ridge-law}, the band~\eqref{eq:ridge-band}, and the stopping rule and speed bound specified above. Then one has
\bel{eq:ridge-occupation}
 \mathbb P(\sigma<\infty)
 \lesssim_n\int_{cL}^{\infty}
 \Bigl(\int_{\mathcal B_d}\frac{d\mu_d(p)}{h(d,p)}\Bigr)\,\mathrm{d}(\log d).
\ee
In particular, if $\mu_d$ restricted to $\mathcal B_d$ is dominated by $K_L\,dV_{\rm hyp}$ for almost every $d\geq cL$, one has
\bel{eq:ridge-occupation-rate}
 \mathbb P(\sigma<\infty)\lesssim
 \begin{cases}
 K_L L^{-1/3},&n=4,\\
 K_L L^{-1/2},&5\leq n\leq9 .
 \end{cases}
\ee
\end{proposition}

This argument includes a contact interrupting a bounce; the comparison with a geodesic in the later subsections does not require the Einstein development to continue past contact.

\begin{proof}
\bse
We parametrize a trajectory by $u=\log d$. By~\eqref{eq:rolling-hyperbolic-speed} its hyperbolic speed is at most one. For each wall, the squared hyperbolic norm of the gradient of $p\mapsto w_A\cdot p$ is $2+(w_A\cdot p)^2$. Also $|\partial_u\log p_{\rm tot}|\leq1$, since the total component is a timelike linear form. On the band, the two nonnegative heights realizing the minimum are at most $6h$, and $h$ is bounded by the proof of~\autoref{lem:ridge-band}. For $y=dp_{\rm tot}$ we have $\partial_u\log h=(y\fsub'(y)/\fsub(y))(1+\partial_u\log p_{\rm tot})-1$. Since $0\leq y\fsub'(y)/\fsub(y)\leq1/2$, we obtain almost everywhere on the band
\be
 |\partial_u m|\lesssim_n1,\qquad |\partial_u\log h|\leq1,\qquad
 \Bigl|\frac{d}{du}\Bigl(\frac{m}{h}\Bigr)\Bigr|\lesssim_n\frac1h .
\ee
The bound for $\partial_u m$ follows by taking the minimum of finitely many locally Lipschitz functions, also when the minimizing pair changes.

Initially $m/h>3$ for large $L$. For a trajectory with finite contact we integrate from the last value $m/h=3$ before contact to the first value $m/h=2$. Between these two times the trajectory lies in the band, even if the minimizing pair changes. Using the last inequality, we obtain
\be
 1\lesssim_n
 \int_{\log\rho_0}^{\log d_*}
 \frac{\mathbf 1_{\mathcal B_{\exp u}}(\va^{\text{unit}}(\exp u))}
 {h(\exp u,\va^{\text{unit}}(\exp u))}\,du .
\ee
With $\mathbf 1_{\{\sigma<\infty\}}$ on the left this inequality holds on every observed trajectory, since the integrand is nonnegative on histories stopped for another reason. Integrating over the initial pairs and applying Tonelli's theorem proves~\eqref{eq:ridge-occupation}. The integral of the weighted volume in~\eqref{eq:ridge-band-volume} over $d\geq cL$ gives the respective powers of $L$ in~\eqref{eq:ridge-occupation-rate}.
\ese
\end{proof}

\subsection{A criterion involving two wall heights}

\paragraph{The joint mass of two small heights.}
We work with the same probability $\mathbb P$ and the same stopping rule as in~\eqref{eq:stopped-positions}. For $u=\log d$, we partition the part of the band $\mathcal B_d$ reached up to stopping according to a pair $A,B$ attaining the minimum in~\eqref{eq:ridge-band}, breaking ties in a fixed order. We denote by $E_{AB}(D,r)$ the set of initial pairs and radial times $u$ in this part satisfying
\be
 \rho_0\leq d<d_*,\qquad D\leq d<2D,\qquad r\leq h(d,\va^{\text{unit}}(d))<2r ,
\ee
where $D=2^j cL$, $j\geq0$, and $r$ runs over dyadic scales of the normalized width, not spatial radii.

\begin{proposition}[A bound for first contacts from the joint mass of two small heights]\label{prop:ridge-two-height}
Under the hypotheses of~\autoref{prop:ridge-occupation}, suppose that for some $\delta>0$ the following estimate holds uniformly in $D,r$ and the pair of walls:
\bel{eq:ridge-two-mass}
 \int\!\!\int\mathbf 1_{E_{AB}(D,r)}\,du\,d\mathbb P\leq K_L r^{1+\delta}.
\ee
Then $\mathbb P(\sigma<\infty)\lesssim_{n,\delta,c} K_L L^{-\delta/3}$. In particular this probability tends to zero if $K_L=o(L^{\delta/3})$.
\end{proposition}
\begin{proof}
By the proof of~\autoref{lem:ridge-band}, $\max_i Z_i\lesssim d^{1/3}$ and $h\asymp(\max_i Z_i/d)^{1/2}$, so $r\lesssim D^{-1/3}$. On this class the weight in~\eqref{eq:ridge-occupation} is at most $1/r$. Summing first in $r$ and then in $D$ gives
\be
 \mathbb P(\sigma<\infty)
 \lesssim_n K_L\sum_{j\geq0}\sum_{r\lesssim (2^jcL)^{-1/3}}r^\delta
 \lesssim_{n,\delta,c} K_L L^{-\delta/3}.\qedhere
\ee
\end{proof}

\paragraph{Change of variables on Gaussian slices.}
On $E=E_{AB}(D,r)$ both normalized heights lie in $[0,12r]$. In the disintegration~\eqref{eq:conditional-seed-slice}, $\theta$ is a scalar Gaussian coordinate and $\xi$ includes the remaining variables and the center. For fixed $\xi$, we change the two variables $(u,\theta)$ to the two normalized heights $Z=(w_A\cdot p,w_B\cdot p)$. Its determinant $J$ is given by~\eqref{eq:two-height-jacobian}, with the variation of the heights at fixed radial time. On the portion $E^{\rm reg}$ covered by countably many jointly measurable pieces of $C^1$ charts in $(u,\theta)$ with $J>0$, the mass is
\bel{eq:ridge-preimages}
 \int_{[0,12r]^2}\!\!\int
 \sum_{\substack{(u,\theta,\xi)\in E^{\rm reg}\\Z(u,\theta,\xi)=z}}
 \frac{f_L(\theta,\xi)}{J(u,\theta,\xi)}\,d\mu_{\rm aux}(\xi)\,dz .
\ee
Indeed, the inverse function theorem allows us to partition the regular set into disjoint injective pieces. We change variables on each piece and sum by Tonelli's theorem. For fixed $\xi$ we count every preimage, including those on interrupted passages. Here $f_L$ is the density in the conditioned law, not a density normalized anew on each slice. To establish~\eqref{eq:ridge-two-mass}, it suffices to bound the inner integral averaged over the square by $\Obig(K_L r^{-1+\delta})$ and the remaining mass, including the part with $J=0$, by $\Obig(K_L r^{1+\delta})$. When using several Gaussian directions we first partition the event and bound the sum of their contributions. Absolute continuity of the initial law in $\theta$ alone does not control this exceptional set.

\subsection{Angular estimates for power-law thresholds}
\label{subsec:radial-comparison}

\paragraph{Accuracy of the comparison with a geodesic.}
We now use the angular estimates of~\autoref{prop:geometric-cones}. To estimate the directions which can lead to contact, the comparison is needed only at the contact point. The comparison geodesic can be followed beyond contact, even if the Einstein trajectory stops there. Its time in the enlarged region compensates for one power of the enlarged width.

\Needspace{4\baselineskip}
\begin{proposition}[Probability of ridge contacts by angular comparison]\label{prop:radial-ridge-comparison}
Let $3\leq n\leq9$. Use the joint law and first contact convention described above, with a fixed power $1/2\leq\gamma<1$ in~\eqref{eq:single-ridge-law}, $\rho_0\geq cL$, and a fixed interior point $P$ of the chamber. We distinguish two hypotheses:
\bei
\item For each $D=2^jcL$, $j\geq0$, suppose one can choose measurably a direction $\omega_D\in S_P$ and a phase $\tau_D$ on histories reaching $[D,2D)$. These quantities are constant on the shell and $|\tau_D|\leq B$ uniformly, for $B$ fixed. If first contact occurs at radius $d\in[D,2D)$, suppose at this radius that
\bel{eq:radial-ridge-comparison}
 \operatorname{dist}_{\rm hyp}\big(\va^{\text{unit}}(d),\operatorname{Fold}(P\cosh s+\omega_D\sinh s)\big)
 \leq\varepsilon_D,\qquad s=\log(d/L)+\tau_D .
\ee
\item For some fixed $\chi>0$ suppose $\varepsilon_D\lesssim D^{-\chi}$ and $M_D(D^{-\chi}\min(1,L/D))\leq M_L$ for the restricted angular laws of~\autoref{subsec:geometric-cones}.
\eei
Then for $L$ sufficiently large one has
\bel{eq:radial-ridge-cost}
 \mathbb P(\sigma<\infty)\lesssim M_L
 \begin{cases}
 L^{-(1-\gamma)/(1+\gamma)}+L^{-\chi},&n=3,\\
 L^{-(1-\gamma)/(1+\gamma)}+L^{-\chi}(1+\log L),&n=4,\\
 L^{-(1-\gamma)}+L^{-\chi},&5\leq n\leq9 .
 \end{cases}
\ee
\end{proposition}

\begin{proof}
At contact $m(p)=2h(d,p)\leq2h(D,p)$, where $p=\va^{\text{unit}}(d)$. Hence $\omega_D$ belongs to the set~\eqref{eq:geometric-cones} with $I_D=[\log(D/L)-B,\log(2D/L)+B]$. This interval is common to all histories. Applying~\eqref{eq:cone-at-cap-resolution} at the prescribed radius gives
\be
 \mathbb P\bigl(\sigma<\infty,\ D\leq\rho(\sigma)<2D\bigr)
 \leq \nu_D\bigl(\Ccal_D(P,I_D,\varepsilon_D)\bigr)
 \lesssim M_L\,\bigl|\Ccal_D(P,I_D,CD^{-\chi})\bigr|.
\ee
Summing the estimates~\eqref{eq:geometric-cone-angle} over $D=2^jcL$ gives the first term of each rate. In dimension $n=4$ the error contributes at most $C_\chi M_L L^{-\chi}(1+\log L)$, since $\sum_{j\geq0}(1+j)2^{-j\chi}<\infty$. The other error sums are geometric.
\end{proof}

\paragraph{The two heights along a radial interval.}
For $\gamma=1/2$ and $4\leq n\leq9$, suppose that~\eqref{eq:radial-ridge-comparison} holds with the same $\omega_D,\tau_D$ throughout each interval up to first contact or stopping. We can then bound the mass of $E_{AB}(D,r)$ in~\eqref{eq:ridge-two-mass}. Here $ds=du$ and the largest wall height has scale $R\asymp Dr^2$ by~\eqref{eq:ridge-shell-sizes}. After averaging over the prescribed cap, the total component remains comparable to $R$ and both selected heights are $\Obig(r+D^{-\chi})$. For large $L$ the region of these small heights stays away from $P$, which lies in the chamber interior. For each history we enlarge the interval of its geodesic parameter to the common interval $I_D$; thus the phase may vary from one history to another. Using~\eqref{eq:folded-occupation} and~\eqref{eq:ridge-shell-volume}, we obtain
\be
 \int\!\!\int\mathbf 1_{E_{AB}(D,r)}\,du\,d\mathbb P
 \lesssim M_L(r+D^{-\chi})^2 R^{4-n}.
\ee
Dividing this by $r$ in~\eqref{eq:ridge-occupation} loses precision when $r\ll D^{-\chi}$. In~\eqref{eq:cone-occupation} we instead use a duration comparable to the enlarged width.

\paragraph{Transverse displacement and the choice of phase.}
We explain how the comparison estimate of~\autoref{prop:phase-comparison} gives the required accuracy. For $K=P+\omega_D$, $\bar K=P-\omega_D$, let $U$ be the unfolding product of~\autoref{prop:unfolded-cap} and set $q=U^{-1}\va/d$ and $\lambda=-\log(-G(q,K))$. Here $\lambda$ is the arclength parameter of the comparison, not the unnormalized null component. We denote by $q_\perp$ the component orthogonal to $P,\omega_D$. Since $G(q,q)=-1$ and $G(K,\bar K)=-2$, we have
\be
 q=\tfrac12(1+|q_\perp|^2)e^\lambda K+\tfrac12 e^{-\lambda}\bar K+q_\perp,\qquad
 \cosh\operatorname{dist}_{\rm hyp}(q,P\cosh\lambda+\omega_D\sinh\lambda)
 =1+\tfrac12|q_\perp|^2 .
\ee
The distance at $\lambda$ is $2\operatorname{arcsinh}(|q_\perp|/2)\leq|q_\perp|$. Thus $|q_\perp|+|\lambda-s|\leq\varepsilon_D$ suffices for~\eqref{eq:radial-ridge-comparison} after folding. For $4\leq n\leq9$, \autoref{prop:phase-comparison} {allows any fixed $1/2<\chi<1-2\delta$, since $D^{-1+2\delta}(1+\log D)=o(D^{-\chi})$. This range is nonempty by~\eqref{eq:position-exponents}.} With the cap bound at this resolution one recovers the solid billiard rates in~\eqref{eq:solid-cone-sum}. The estimate below for the logarithmic threshold uses its own stopping rule.

\subsection{Angular estimates for excursions to a cusp}
\label{sec:cusp-probability}

\paragraph{The test for a cusp excursion.}
For the position test~\eqref{eq:position-growth}, we need only a bounded hyperbolic displacement. Indeed, the logarithm of the total component is $1$-Lipschitz in hyperbolic distance. The total components of the two positions are therefore comparable, and the cusp estimate in Step~{\bf 1} of~\autoref{prop:geometric-cones} applies at this coarser resolution.

If the thickness satisfies~\eqref{eq:strong-ridge-position}, the position bound follows up to first contact with a ridge. We must then estimate the probability of reaching that wider band, using its own width. For the logarithmic thickness we give the corresponding estimate in~\autoref{cor:log-ridge-contact} below. For a square-root threshold the position test is a separate possible stop.

\begin{corollary}[Probability of large cusp excursions]\label{cor:position-cost}
For $4\leq n\leq9$ let the initial normalized positions range in a compact set, with $\rho_0\asymp L$. Assume the speed bound~\eqref{eq:rolling-hyperbolic-length} and a comparison of the form~\eqref{eq:radial-ridge-comparison}, with uniformly bounded error and phase at a fixed interior $P$, at the contact with the position threshold. Assume an angular density bound $M_L$ on the unnormalized laws of the directions for histories also stopped when equality first holds at $x_*$ in the bound on the normalized position~\eqref{eq:position-growth}. For fixed $\delta>0$ one has
\bel{eq:position-cost}
 \mathbb P\big(\text{first contact with }\va_{\rm tot}^{\text{unit}}=\rho^{2\delta}
 \text{ before the other stops}\big)
 \lesssim_\delta M_L L^{-2\delta(n-2)}.
\ee
\end{corollary}
For the developments of~\autoref{thm:cusp-closure}, the same conclusion applies to first contact anywhere on the ball, provided the comparison and density bounds hold up to this stop. By Step~{\bf 2} of that proof the ratio $\va_{\rm tot}^{\text{unit}}/\rho^{2\delta}$ on the reference line labelled $x_*$ is then at least any fixed $0<\vartheta<1$ for large $L$. The proof uses the threshold $\vartheta D^{2\delta}$ in this case.

\begin{proof}
At contact with $D\leq d<2D$ the total component of the normalized position is at least $D^{2\delta}$ (or $\vartheta D^{2\delta}$ for contact on the ball). Bounded hyperbolic displacement changes this lower bound only by a fixed factor. By~\eqref{eq:cone-occupation} with $\ell=1$ and the cusp volume bound~\eqref{eq:chamber-cusp-volume}, the set of comparison directions has area $\lesssim D^{-2\delta(n-2)}$ on the common interval $I_D$ specified in the proof of~\autoref{prop:radial-ridge-comparison}. Multiplying by $M_L$ and summing over $D$ proves~\eqref{eq:position-cost}.
\end{proof}
\paragraph{An alternative using the distribution of positions.}
For an estimate directly from~\eqref{eq:stopped-positions}, we use the law stopped also at the position threshold. The speed bound gives $|\partial_u\log\va_{\rm tot}^{\text{unit}}|\leq1$. A trajectory reaching the threshold on the reference line has traversed at least one unit of $u=\log d$ since the initial positions range in a compact set and the threshold tends to infinity as $L$ increases. Throughout the last unit interval before contact its total component is at least $e^{-1}d^{2\delta}$. Integrating over these histories and using nonnegativity on the others, we bound the probability by
\be
 \int_{cL}^{\infty}\mu_d\{p:p_{\rm tot}\geq e^{-1}d^{2\delta}\}\,\mathrm{d}(\log d).
\ee
Domination by $M_L\,dV_{\rm hyp}$ on these tails alone therefore gives~\eqref{eq:position-cost}, where $M_L$ now denotes the bound for the density of positions rather than directions. The resulting probability bound tends to zero if $M_L=o(L^{2\delta(n-2)})$.

\paragraph{Control by masses of angular caps.}

On $D\leq d<2D$, varying the direction in~\autoref{prop:unfolded-cap} by $\Obig(L/D)$ gives bounded hyperbolic displacement. We can therefore average over caps of this size.

These directions are measurable since they are evaluated at the first reached radius in the shell using successive hitting times and the continuous matching~\eqref{eq:unfolded-incoming}. We use the unnormalized measure $\nu_D$ of~\autoref{sec:angular-distribution} and define $r_D\coloneqq\min(1,L/D)$.
\subsection{Probability bounds for logarithmic thresholds}
\paragraph{The normalized width of the logarithmic band.}
We now estimate contact with the wider ridge band defined by the logarithmic thickness in~\eqref{eq:single-ridge-law}. We begin with the occupation estimate for positions, and then use masses of angular caps for the mixture constructed in~\autoref{sec:angular-distribution}.

\begin{corollary}[Occupation estimate for logarithmic ridge thresholds]\label{cor:log-ridge-contact}
In the setting of~\autoref{prop:ridge-occupation}, with $4\leq n\leq9$ and the same initial conditions and speed bound, replace the square-root thickness by the logarithmic thickness $\fsub$ of~\eqref{eq:single-ridge-law} and its normalized width $h_{\log}$ of~\eqref{eq:log-cone-width}. We use these in the first contact test~\eqref{eq:first-central-ridge} and the band~\eqref{eq:ridge-band}, respectively. Write $h=h_{\log}(d,p)$ in this proof only. Define the law~\eqref{eq:stopped-positions} using this new test and the competing stopping tests. If its restriction to the new band is bounded by $K_L\,dV_{\rm hyp}$ for almost every $d$, then one has
\be
 \mathbb P(\sigma<\infty)\lesssim_{n,\beta} K_L
 \begin{cases}
 (\log L)^{1-\beta/2},&n=4,\quad \beta>2,\\
 (\log L)^{1-\beta}\log\log L,&n=5,\quad \beta>1,\\
 (\log L)^{1-\beta},&6\leq n\leq9,\quad \beta>1 .
 \end{cases}
\ee
\end{corollary}
\begin{proof}
\noindent{\bf 1.} \emph{The weighted volume of the band.}
In the dyadic decomposition of~\autoref{lem:ridge-band}, write $R$ for the scale of the largest wall coordinate of the normalized position. The sum of the others is $\lesssim_n R^{-1}$, so $h\lesssim_n R^{-1}$ on the band. Since $p_{\rm tot}\asymp_n R$ and $\Lambda(dp_{\rm tot})\asymp\log(dR)$, this gives $R^2\lesssim_{n,\beta}(\log(dR))^\beta$. Taking logarithms first excludes $\log R\geq\log d$ for large $d$, and then yields $\log R=\Obig_{n,\beta}(\log\log d)$. Consequently, one has
\be
 R\lesssim_{n,\beta}(\log d)^{\beta/2},\qquad h\asymp_{n,\beta} R(\log d)^{-\beta}.
\ee
As in that lemma the two small coordinates cost $\Obig(h^2)$, and the remaining free coordinates cost $\Obig(R^{4-n})$ after elimination and integration in the largest coordinate. Dividing by $h$ gives $\Obig_{n,\beta}(R^{5-n}(\log d)^{-\beta})$. In dimension 4 the dyadic sum of $R$ costs a factor $(\log d)^{\beta/2}$; in dimension 5 the number of scales costs a factor $\log\log d$; in higher dimensions the sum of $R^{5-n}$ is bounded. These three cases give the corresponding integrands in the occupation estimate.

\vskip.2cm
\noindent{\bf 2.} \emph{Time spent in the band before contact.}
Initially $m/h>3$ since $\fsub(y)=o(y)$ and the initial directions of $\va$ stay in a compact subset of the chamber interior. Along the observed trajectory, $0\leq y\fsub'(y)/\fsub(y)\leq1$ for large $y$ and $0\leq\partial_u\log(dp_{\rm tot})\leq2$ for $u=\log d$. Thus $|\partial_u\log h|\leq1$. Since $h$ is bounded on this band, the bound for $|\partial_u(m/h)|$ and the last crossing argument in the proof of~\autoref{prop:ridge-occupation} still apply. Integrating the three weighted volume bounds against $K_L\,d(\log d)$ from $cL$ to infinity proves the estimates.
\end{proof}

\paragraph{Angular resolution for the logarithmic threshold.}
We now use the angular estimate~\eqref{eq:log-cone-angle}, which requires no density for the positions. With $a_D=(\log D)^{-\beta}$ as in~\eqref{eq:log-cone-width}, we take $r_D=a_D\min(1,L/D)$. For the law of~\autoref{lem:angular-patch-law}, let $\nu_D$ be the angular measure of~\autoref{sec:angular-distribution} stopped as in~\autoref{cor:log-ridge-contact}. With the notation of~\autoref{subsec:geometric-cones} for the mass of spherical caps, we write
\be
 M_D=M_D(r_D)=\sup_\omega\frac{\nu_D(B_{\rm sph}(\omega,r_D))}{r_D^{n-2}} .
\ee
\Needspace{6\baselineskip}
\begin{proposition}[Angular probability bounds for logarithmic ridge thresholds]\label{prop:log-band-angular}
For $4\leq n\leq9$ take the law of~\autoref{lem:angular-patch-law} and consider first contact with the logarithmic threshold of~\autoref{cor:log-ridge-contact}, with $\beta>2$ for $n=4$ and $\beta>1$ for $5\leq n\leq9$. Assume the hypotheses of~\autoref{prop:phase-comparison} up to stopping. Then one has
\be
 \mathbb P(\sigma<\infty)\lesssim_{n,\beta}
 \sum_{D=2^jcL,\ j\geq0} M_D
 \begin{cases}
 a_D^{1/2},&n=4,\\
 a_D\log(1/a_D),&n=5,\\
 a_D,&6\leq n\leq9 .
 \end{cases}
\ee
For $D\leq L\exp(\sigma_* L^{1/3}/2)$ one has $M_D\lesssim1$ with $\sigma_*$ from~\eqref{eq:direction-drift}. Hence the probability of first contact in these shells is bounded by the same rates as in~\autoref{cor:log-ridge-contact}, now with a uniform constant and without its hypothesis on the density of positions.
\end{proposition}
\begin{proof}
At contact with $D\leq d<2D$ the normalized position $p$ satisfies $m(p)=2h_{\log}(d,p)\leq2h_{\log}(D,p)$. By~\autoref{prop:phase-comparison} we may use the common interval $I_D$ from~\autoref{subsec:geometric-cones} with error $\lesssim {D^{-1+2\delta}(1+\log D)}=o(a_D)$. Averaging over a cap of radius $r_D$ adds at most $Ca_D$. The logarithmic version of~\eqref{eq:cone-at-cap-resolution} gives
\be
 \mathbb P\bigl(\sigma<\infty,\ D\leq\rho(\sigma)<2D\bigr)
 \lesssim M_D\,\bigl|\Ccal_D^{\log}(P,I_D,Ca_D)\bigr|.
\ee
We apply~\eqref{eq:log-cone-angle}, using $a_D(1+\log(1/a_D))\lesssim a_D^{1/2}$ for $n=4$, and sum over the shells. This includes contacts during an interrupted bounce.

For $D\leq L\exp(\sigma_* L^{1/3}/2)$ we have $r_D\gtrsim L^{-\beta/3}\exp(-\sigma_* L^{1/3}/2)$. Thus the drift in~\eqref{eq:direction-drift} is $o(r_D)$ uniformly. Each cap pulls back into the initial cap of twice the radius. The initial density bound of~\autoref{lem:angular-patch-law} gives $M_D\lesssim1$ on this range, and we sum as in~\eqref{eq:log-cone-sum}.
\end{proof}
\paragraph{Comparison of the two stopping rules.}
For a common initial law and on the same Einstein histories with the same competing stops, the probability bound for the wider band also applies to first contact with any fixed power in~\eqref{eq:single-ridge-law}. Indeed, $\vatot=dp_{\rm tot}\geq cL$ and the logarithmic thickness exceeds $1+y^\gamma/(16n^2)$ for $y\geq cL$ and $L$ large. Here $h$ denotes the width for this power. Initially $m>2h_{\log}$. By continuity, every history reaching $m=2h$ has already reached $m=2h_{\log}$. This inclusion uses only the history up to the earlier contact. The sharper rates in~\eqref{eq:radial-ridge-cost} require a cap estimate up to the later contact. We address that estimate directly for powers satisfying~\eqref{eq:strong-ridge-position} in~\autoref{prop:angular-increment-comparison} below.

\subsection{Uniform angular concentration during the Einstein evolution}

\paragraph{Comparison of different reflection histories.}
In~\autoref{lem:angular-patch-law} the bound $|\va(t_0)-\rho_0 P|\leq1$ gives the initial alignment required by~\autoref{prop:phase-comparison}. On each shell we use the direction at the first radius reached, keeping the mass of the histories reaching that radius without dividing by the surviving probability. The drift estimate~\eqref{eq:direction-drift} alone does not compare the error with the separation of two nearby initial directions.

We use short paths of exact vacuum data joining two initial parameters. For nearby parameters we work with a weaker stopping threshold, so that the comparison of the physical fields can give a strict margin along the intermediate solutions. The corrected unfolded velocity cancels the large active force in the inner region of a bounce. The correction is switched off where that force is already exponentially small. Its local expression agrees across a turn, without differentiating products of reflections. {The constant in~\eqref{eq:position-coarse-variation} may depend on $L$. To obtain~\eqref{eq:angular-uniform-variation} uniformly in $L$, we estimate the variation directly from its initial pointwise norm up to the cutoff. Only the higher orders are recovered from the integral energy, where the decay in the order of differentiation absorbs the cost of the initial change of variables.} This controls the derivative of each increment of the direction. For more widely separated parameters the absolute drift estimate suffices. Summing the resulting bounds on differences of increments gives a lower bound for the separation of directions, and hence a uniform bound on the mass of spherical caps.

\begin{proposition}[Uniform bounds for angular concentration up to first contact]\label{prop:angular-increment-comparison}
Let $4\leq n\leq9$. For the stop~\eqref{eq:first-central-ridge} take a power satisfying~\eqref{eq:strong-ridge-position} or the logarithmic thickness with $\beta$ as in~\autoref{prop:log-band-angular}. One uses the regular pointed developments of~\autoref{thm:cusp-closure} on the prescribed doubled balls with fixed center, as specified in Step~{\bf 4} of the proof below. For each sufficiently large $L$, one can choose the mixture of~\autoref{lem:angular-patch-law}, independently of the radial scale and of future contact, and the directions of~\autoref{prop:phase-comparison}, so that the following properties hold.
\bei
\item For fixed noises in all charts and fixed center, write $\theta$ for the initial angular parameter and $\Delta_D=\omega_{2D}-\omega_D$ for the increment between the first directions reached in consecutive shells. For two histories reaching $2D$ before or at first contact, even with different reflection sequences, one has the following bound for some $\kappa>0$ independent of $L,D$ and the chart sizes
\bel{eq:angular-increment-pair}
 |\Delta_D(\theta)-\Delta_D(\widetilde\theta)|
 \lesssim e^{-\kappa D^{1/3}}|\theta-\widetilde\theta|.
\ee
\item The restricted angular laws satisfy $M_D(r)\lesssim1$ for every $0<r\leq1$ on every reached shell. For fixed parameters one obtains the rates in~\eqref{eq:radial-ridge-cost} for the power law and those of~\autoref{cor:log-ridge-contact} for the logarithmic thickness, with constants independent of $L$.
\eei
\end{proposition}
\begin{proof}
\noindent{\bf 1.} \emph{Short paths of vacuum initial data.}
Use the middle half of each subcube of side $l$ in~\autoref{lem:angular-patch-law}, with unchanged mixture weights. The parameter density increases by at most $2^{n-2}$. Draw the restricted noises for all charts independently and use the one belonging to the selected subcube. {By Step~{\bf 2} of that proposition we have $C^1$ approximation of the exact family in the initial norm at radius $R_0/2$.}

{The straight segment in the seed space from an exact datum to its perturbed Fourier approximation stays in the chart when the error is small. Its projected length in this norm tends to zero uniformly on each cube, since the differential is bounded there. The bounds for this approximation may depend on $L$ and the chart. We use them only to choose the initial law.}

Use angular coordinates on the fixed cube. For $f(u)=u$ the exact family varies only in the spatially constant velocity. Since the inverse angular parametrization has bounded differential, the small root estimate of~\autoref{subsec:angular-rank} gives
\bse
\be
 \|\partial_\theta U(t_0)\|_{G^\infty_{s,R_0/2}}\lesssim L^{-1}
\ee
for that family, including the inverse frame. On each middle half we require the error in this differential to be at most $L^{-1}$ and the angular map in coordinates to differ from the identity by less than $l/8$ in value and $1/2$ in differential. For distinct middle halves we also require each segment joining a seed to its exact datum to have projected length at most $l/L$. These choices are possible on the finitely many smaller charts by the preceding argument, first fixing $L$ and the subdivision, then the approximation and noise, independently of $D$.

Within a middle half we use the parameter segment. Between two middle halves we use the two projected segments and the intervening exact curve, keeping the noise of each chart fixed. Since in the latter case $|\theta-\widetilde\theta|\geq l/2$, both constructions give
\be
 \operatorname{length}_{G^\infty_{s,R_0/2}}\lesssim L^{-1}|\theta-\widetilde\theta|,
 \qquad |\omega_0(\theta)-\omega_0(\widetilde\theta)|\gtrsim|\theta-\widetilde\theta|.
\ee
\ese
For the second inequality we integrate the differential error within a chart and use the two value errors between charts. All paths satisfy the strict initial bounds. Fix $c_n/2<c<c_n$. We keep $|\rho_0-c_nL|\leq1$ along the paths, so the initial radius belongs to the first shell for all data when $L$ is large.

\vskip.2cm
\noindent{\bf 2.} \emph{Uniform estimates for the first variation.}
We parametrize each $C^1$ piece of the path by a parameter $\xi$ of speed at most one in the initial $G^\infty_{s,R_0/2}$ norm, including the variations of both frame matrices as in~\autoref{subsec:linearized-variables-reference}. For a nonconstant piece we add its mean speed before integrating to define $\xi$. This at most doubles its length and avoids a singular reparametrization at stationary points. Constant pieces make no contribution. We write $\varepsilon_0$ for the initial norm of the resulting tangent, so $\varepsilon_0\leq1$. We fix the center and the prescribed doubled balls. We first work on regular intervals on which the hypotheses of~\autoref{thm:cusp-closure} hold, using the weaker central threshold $3\fsub(\vatot)/2$ and the margin $5\fsub(\vatot)/4$ on the whole ball. Step~4 will justify continuation of the intermediate solutions without using the conclusion of the present proposition.

On finite regular intervals the variation is the linearized solution. Indeed in wave coordinates the difference equation has as source the difference of the principal coefficients times second derivatives of the other solution, together with differences of lower order terms. At any fixed sufficiently high Sobolev index the local energy estimate and the higher norms bound the difference by the initial step. Two orders lower the quadratic Taylor remainder divided by that step tends to zero by the same estimate. Differentiating the transport of the spatial coordinates then gives the variation in the billiard gauge. These local arguments on successive regular slabs require no uniform lifetime as $D$ increases.

Write $\tau=2+t$, $\tau_{2q}=2+t_{2q}$ for the preceding Kasner start and $K=\Kmax(t)$, using the preceding start and the old cutoff at a left trace. Let $z$ be the reference radius of Step~2 of~\autoref{thm:cusp-closure}. In this step only, take $R=z_1(t)=c_1\tau^{-D_1}$, with fixed $c_1>0$, $D_1$ sufficiently large and $\sigma_1>0$ fixed. These choices do not change the cutoff or the reference radius. We prove that, for each fixed $j$, the variation at fixed time satisfies
\bse
\bel{eq:angular-uniform-variation}
 \sup_{\rho(t,x_*)\leq 2D}\|\ehat^j U'(t)\|_{L^\infty(\Mcal_t)}
 \leq C_j\exp(C_j D^{2\delta}\log D)
\ee
up to the weaker stopping time, with constants independent of $L$, the chart sizes and the sequence of reflections.

\smallskip\noindent\emph{The energy and the orders above the cutoff.}
The reference estimates of Steps~2 and~6 in the proof of~\autoref{thm:cusp-closure} bound the full norms of the reference fields at $z$ with up to three additional derivatives by fixed polynomials in $\tau$. The homogeneous norms at $e^{\sigma_1}R$ gain the factor $e^{\sigma_1}R/z$. In particular the coefficients in the symmetric linearized equations satisfy the bounds of Step~7, namely
\be
 C_{\rm lin}\leq 2C_n,\qquad
 \sum_{k\geq1} B_k^\infty+\sum_{k\geq0} C_k^\infty\leq C\tau^{-2}.
\ee
All constants here are uniform: the coefficient of order zero is controlled by the relative error estimate~\eqref{eq:energy-scale-small}, and the positive orders are estimated by the reference bounds and the smaller radius, using the exponential weights in~\eqref{eq:energy-reference-coefficients}. The factor $1/\vbtot$ has a polynomial norm, since the lower bound is inverse polynomial and the homogeneous seminorm is arbitrarily small at this radius. In estimating the commutators we use all the reference orders, not just those below $K$.

For clarity we estimate the two conversions of variables separately. The identities in the proof of~\autoref{lem:energy-stable-conversion} express the symmetric variables in terms of $U'$ and fixed first spatial derivatives, and recover the unweighted $U'$ from the symmetric variables using the inverse weights, $1/\vbtot$ and the frame matrices. Every coefficient in these formulas is a sum of products of reference fields with a fixed number of derivatives and of exponential weights. For any one of the finitely many linear forms $\ell$ occurring in the weights, the pointwise value of $e^{\ell(\va)}$ is bounded by $e^{C_\ell a_*}$, as $|\va|\lesssim a_*$. Its norm at $e^{\sigma_1}R$ is bounded by a fixed multiple of this quantity, by the product and exponential estimates and the small homogeneous seminorm of $\ell(\va)$ there. The other coefficients have polynomial norms. This gives bounds for both conversions with constants independent of $L$ after the explicit factor $e^{Ca_*}$. At $t_0$ we have $a_*(t_0)\lesssim L$ and $e^{\sigma_1}R(t_0)<R_0/4$ for large $L$. The radius gap pays for the fixed shifts in the initial conversion, including the first derivative in the spatial energy. Thus the initial symmetric integral norm is at most $C\varepsilon_0\tau_0^m e^{CL}$, uniformly in its truncation order.

We now integrate~\eqref{eq:ibis-balance} for the symmetric variables, with $-\del_t R/R=D_1/\tau$ absorbing the field commutator and $\tau^{-2}$ integrable. As in Step~7, the integral of the zeroth-order growth rate is bounded by $C a_*(t)+C$, using the spatial oscillation of $\vbtot$. Converting back only at the observation time yields
\be
 \|U'(t)\|_{G^2_{s,e^{\sigma_1}R|N}}
 \leq C\varepsilon_0\tau^m \exp\big(C(L+a_*(t))\big)
\ee
for every $N$. The explicit conversion factor is used only in this integral estimate; in particular, we do not use it to start a new pointwise estimate at each bounce.

\ese
By~\eqref{eq:position-passage}, the prescribed radius and the unchanged cutoff~\eqref{eq:maximum-pointwise-order}, we have
\bse
\be
 K\asymp \tau_{2q},\qquad L\lesssim \tau_{2q}^{1/2},\qquad
 \tau\lesssim \tau_{2q}^{7/5},\qquad a_*+\log^+(1/r)\lesssim \tau_{2q}^{49/60}.
\ee
For a fixed nonnegative integer $\nu$, apply~\autoref{lem:missing-orders} to the orders $j+\nu\geq {K-1}$ of a shifted variation. The radius ratio is $e^{-\sigma_1 j}$; the factor $R^{-\nu}$ and the Sobolev and factorial shifts contribute only fixed powers of $\tau$ and $1+j$. Including the factor $r^{-n/2}$, we bound their sum by
\be
 C_\nu\varepsilon_0\tau^{m_\nu}r^{-n/2}e^{C(L+a_*)}
    \sum_{j\geq {K-1-\nu}}(1+j)^{m_\nu}e^{-\sigma_1 j}
 \leq C_\nu\varepsilon_0 e^{-\sigma_1 K/2}.
\ee
Indeed $L+a_*+\log^+(1/r)+\log\tau=o(K)$ uniformly as $L$ increases, also at the old cutoff on a left trace. The estimate is made with arbitrary finite truncation, then with the full sum by monotone convergence. {For $j+\nu\leq K-2$}, the factorial ratio is bounded by $(1+K)^{s\nu}$. Consequently,
\be
 \|\ehat^\nu U'\|_{G^\infty_{s,R}}
 \leq C_\nu\bigl(1+K^s/R\bigr)^\nu
              \|U'\|_{G^\infty_{s,R|{K-2}}}
       +C_\nu\varepsilon_0 e^{-\sigma_1K/2}.
\ee
\ese
{The initial tangent is controlled directly in the pointwise norm at $R_0/2$, including both frame matrices. Recovering that norm from the integral size of~\autoref{thm:rolling-linear-stability} would introduce a factor depending on the initial ball. Here the factor $e^{CL}$ occurs only in the integral estimate for the tail, where the radius gap absorbs it uniformly in $L$.}

\smallskip\noindent\emph{The position, velocity and wall integral on one passage.}
Let $l_i$ be the entrance of a bounce and put {$\widetilde t_i=2+l_i$ as in~\autoref{thm:cusp-closure}}. All norms at a time $v$ in this (possibly unfinished) passage are taken on $\Mcal_v$ at $R(v)$. We denote by $\mathcal V_i^{\rm in}=\varepsilon_0+\|U'(l_i)\|_{G^\infty_{s,R(l_i)}}$ the size of the incoming variation and by $\mathcal V_i=\varepsilon_0+\sup_v\|U'(v)\|_{G^\infty_{s,R(v)}}$ the corresponding supremum on the portion reached so far. The latter is finite on every finite regular portion by the integral bound, the radius gap and~\autoref{lem:missing-orders}. In all time integrals we may restrict earlier fields to the later ball and use the smaller radius, since the balls are nested and $R$ decreases. By~\eqref{eq:position-passage}, all fixed powers of the time on this passage are bounded by fixed powers of ${\widetilde t_i}$.

The proof of~\autoref{lem:linearized-wall-remainder} estimates each discarded term by keeping its entire exponential weight as one factor. In the full norm at $R$ the reference factors and their fixed shifts have polynomial bounds and the homogeneous seminorm of each exponent is small. A variation of a discarded term is a sum of products of these factors with a single $\ehat^\nu U'$ of order at most two; an additional spatial derivative retains the exponential factor and increases the shift to at most three. The preceding shift estimate therefore bounds each such term, also after one additional spatial derivative, by
\bse
\be
 C {\widetilde t_i}^m e^{-b{\widetilde t_i}^{1/6}}\mathcal V_i
\ee
with some fixed $b>0$. The same bound with no variation holds without $\mathcal V_i$. In particular it applies to the tangential acceleration, the remainder in the normal equation and $\del_v C_{A_i}$, by the protected components of~\autoref{prop:linear-gravity-protected} and~\autoref{prop:linear-symmetry-protected}. Fixed powers of the duration can always be included in the polynomial or absorbed by decreasing $b$. There is no assumption of uniform smallness of the variation in this argument.

For the active wall, set $u=w_{A_i}\cdot\vb$, $C=C_{A_i}$ and $\mu^2=u^2+4C^2e^{-2w_{A_i}\cdot\va}$. By Step~2 of~\autoref{thm:cusp-closure}, $|C|\geq c_0/2$ and $\mu\gtrsim {\widetilde t_i}^{-5/6}$ up to the observation time, including at a turn. In the full norm at $R$ the norms of $1/C$, $\mu$ and $1/\mu$ and their fixed shifts are polynomially bounded: the homogeneous seminorm of the argument of each inverse or square root is made small relative to its pointwise lower bound by the choice of $D_1$. We apply the identities for $\del_v\mu$ and $\del_v X-\mu$ in~\autoref{prop:linear-local-trajectories}. Every term in their variations contains a discarded factor or its variation. In seeing this, one may first express $\mu'$ algebraically in terms of $u',C'$ and $w_{A_i}\cdot\va'$. At entry
\be
 X'(l_i)=
 \frac{u_i'+u_i\big(w_{A_i}\cdot\va'(l_i)-C_i'/C_i\big)}
      {\mu(l_i)} .
\ee
Here $u_i=u(l_i)$ and $C_i=C(l_i)$. This and the variation of $\mu^2$ cost at most a polynomial times $\mathcal V_i^{\rm in}$, also after one spatial derivative by the shift estimate at entry. Integrating the varied identities gives the same cost for $\mu'(v)$ and $X'(v)$, with additional cost $C{\widetilde t_i}^m e^{-b{\widetilde t_i}^{1/6}}\mathcal V_i$. In the reconstruction of $u'$ we use
\be
 u'=\frac{u}{\mu}\mu'+\mu\bigl(1-u^2/\mu^2\bigr)X',
\ee
so no division by $u$ or differentiation of an exponential of $X$ is needed. The tangential equation followed by $\del_v\va'=\vb'$ now gives the same bounds for $\va',\vb'$ and their first spatial derivatives. If a passage is treated as direct with all forces exponentially small, the bounds follow by direct integration instead.

Write $J(v)=2C(v)e^{-2w_{A_i}\cdot\va(v)}$ and $I_i(v)=\int_{l_i}^v J(w)\,dw$, as in~\eqref{eq:accumulated-impulse}. To vary~\eqref{eq:upper-primitive}, use the normal equation $\del_v u=2CJ+\mathfrak r$, where $\mathfrak r$ is discarded. The exact error in that primitive is the negative integral of $2(C-C_i)J+\mathfrak r$. The increment $C-C_i$ and its variation are single integrals of the discarded evolution of $C$ and of its variation. Thus the differentiated primitive, with one spatial derivative if needed, gives
\be
 \|I_i'(v)\|_{G^\infty_{s,R}}+
 \|\ehat I_i'(v)\|_{G^\infty_{s,R}}
 \leq C {\widetilde t_i}^m\bigl(\mathcal V_i^{\rm in}+ e^{-b{\widetilde t_i}^{1/6}}\mathcal V_i\bigr).
\ee
\ese
In particular, computing the primitive does not require the outgoing velocity or the time of the next exit. All variations here are at fixed times. We fix the wall when differentiating each algebraic splitting of the equations at the reference solution; we do not differentiate the selected wall or the integration endpoints.

\smallskip\noindent\emph{Transfer of the shear, torsion and frame variations.}
We use the exact equation preceding~\eqref{eq:upper-transfer}, without differentiating a frozen-coefficient approximation. Write $F=(\vS,\vT,P,P^{-1})$ and let $L_i$ denote the constant algebraic map there. We denote the operator in~\eqref{eq:spatial-impulse-operator}, with the frame evaluated at the current time, by $\mathcal D_v$. For a fixed wall these equations take the form
\bse
\be
 \del_v F=J L_iF+\mathcal D_v J+E_F(v),
\ee
where $E_F$ consists of the discarded terms. The identities $L_i\mathcal D_v=0$ hold at every time, by the index argument in Step~1 of the proof of~\autoref{prop:impulse-gradient}. The frame and inverse frame form a closed block of the algebraic part, and the differential term is zero in this block. Moreover, $\mathcal D_v$ is a first-order spatial operator whose coefficients are linear in the frame entries. Set $Q(v,w)=\exp((I_i(v)-I_i(w))L_i)$. This is a fixed-degree polynomial in the indicated difference, by the nilpotent actions on the indices; both $Q$ and its first variation are therefore bounded by a polynomial in ${\widetilde t_i}$, with the cost of the variation bounded by the preceding estimate for $I_i'$.

Variation of constants on the frame block gives
\be
 F_{\rm fr}'(v)=Q_{\rm fr}(v,l_i)F_{\rm fr}'(l_i)
   +Q_{\rm fr}'(v,l_i)F_{\rm fr}(l_i)
   +\int_{l_i}^v
      \bigl(Q_{\rm fr}'(v,w)E_{\rm fr}(w)
               +Q_{\rm fr}(v,w)E_{\rm fr}'(w)\bigr)\,dw.
\ee
Here $F_{\rm fr}=(P,P^{-1})$, and $E_{\rm fr}$ is the frame block of the discarded source. Thus its variation costs at most $C{\widetilde t_i}^m(\mathcal V_i^{\rm in}+e^{-b{\widetilde t_i}^{1/6}}\mathcal V_i)$. In the full variation-of-constants formula, $Q(v,w)\mathcal D_w=\mathcal D_w$. Differentiating this identity and using $I_i'(l_i)=0$, we write the variation of the differential contribution as
\be
 \begin{aligned}
 \Bigl(\int_{l_i}^v \mathcal D_w J(w)\,dw\Bigr)'
  &=\int_{l_i}^v \mathcal D_w' J(w)\,dw
       +\mathcal D_v I_i'(v)
       -\int_{l_i}^v (\del_w\mathcal D_w) I_i'(w)\,dw .
 \end{aligned}
\ee
Here the prime denotes data variation, while $\del_w\mathcal D_w$ differentiates its frame coefficients in physical time. Those reference coefficients and their time derivatives have polynomial norms by the frame evolution. The spatial operators on $I_i'$ require just the one shift already estimated. The first integral requires the frame variation just estimated and a first spatial derivative of the reference $J$, which has a polynomial norm. The remaining terms in the variation-of-constants formula are controlled by the initial $F'$, by $Q'$ through $I_i'$, and by the discarded source $E_F'$ and $Q'E_F$. This yields the uniform transfer inequality
\be
 \mathcal V_i\leq C {\widetilde t_i}^m
       \bigl(\varepsilon_0+\|U'(l_i)\|_{G^\infty_{s,R(l_i)}}\bigr)
     + C {\widetilde t_i}^m e^{-b{\widetilde t_i}^{1/6}}\mathcal V_i .
\ee
\ese
This calculation treats the differential term at the current time and requires no bound for the variation of a frozen error. In particular there is no additional factor $e^{CL}$, even in the term with a spatial derivative of $I_i'$. As ${\widetilde t_i}\geq\tau_0\asymp L^2$, the last coefficient is at most $1/2$ uniformly for large $L$.

\smallskip\noindent\emph{Free intervals, exits and iteration.}
On a free interval cut at dyadic time endpoints, we integrate the discarded forces in the equations for $F'$ and $\vb'$, followed by $\del_t\va'=\vb'$. The same shift bound and the free version of~\autoref{lem:linearized-wall-remainder} give the preceding absorption inequality with ${\widetilde t_i}$ equal to the scale at the start of the piece. At a complete exit we pass to the full norm at the continuous radius $R$, not to a newly truncated energy. The estimate for the orders above the old cutoff, applied on the left, controls every newly admitted order and each fixed shift of these orders. The full norm has the required trace: on a finite regular interval, each finite order is continuous upon restriction to the later closed ball, and the integral estimate at the larger radius gives a summable uniform tail. Thus increasing $K$ introduces no new multiplicative factor at an exit.

{Each passage or free piece multiplies $\varepsilon_0+\|U'\|_{G^\infty_{s,R}}$ by at most $C\tau^m$, also before the next exit. There are at most $C(\qnum(t)+\log\tau)$ pieces. The initial norm at $R(t_0)$ is at most $\varepsilon_0$, and each fixed spatial shift costs a polynomial and the tail estimated above. Hence $\|\ehat^j U'(t)\|_\infty\leq C_j\varepsilon_0\exp(C_j(\qnum(t)+\log\tau)\log\tau)$ for every fixed $j$. Using~\eqref{eq:position-count}, $\tau\lesssim D^2$ and $\varepsilon_0\leq1$ gives~\eqref{eq:angular-uniform-variation}.}

\vskip.2cm
\noindent{\bf 3.} \emph{Differentiation of the corrected direction at a turn.}
We work locally at each time and parameter on a common regular slab. Only turns change the unfolding matrix. A turn of wall $A$ occurs at the minimum of the active height, where $v=0$ and $z<\hsub/5$. Conversely, any such zero is on the passage of $A$ by the switching levels and ridge separation. No zero lies on $z=\hsub/5$ by the lower bound for $|v|$ there. Thus earlier turns persist locally with their labels. Indeed they are finite in number and simple since $\del_t v=\mu^2+w_A\cdot F>0$ there, with $F$ the force remainder of~\eqref{eq:unfolded-incoming}. On the compact complement of small time neighborhoods of these zeros no new such zero can appear, by continuity. The initial slice is strictly inside a Kasner epoch.

If the observation itself crosses a turn, let $U_-$ denote the product just before that turn. On both sides, in a neighborhood of the turn, the corrected vector $B$ is $U_-^{-1}(P_A\vb-\mu w_A/2)$ by~\eqref{eq:unfolded-incoming}. At entrance and exit the correction vanishes on an open neighborhood. Thus even when the last reflection changes, the unit direction $\omega$ of the projection of $B$ onto $P^\perp$ has a continuous mixed derivative on each smooth parameter piece. This argument needs no uniform size of the neighborhoods and no common reflection sequence along the path. Using~\eqref{eq:angular-uniform-variation}, on the part of the shell traversed before stopping we obtain
\bse
\bel{eq:angular-fixed-time-drift}
 |\del_t\omega|+|\partial_\xi\del_t\omega|
 \lesssim \exp(-\sigma_* D^{1/3}+C D^{2\delta}\log D).
\ee
We estimate the derivative in the three regions of the correction:
\bei
\item In the inner region we differentiate the identities following~\eqref{eq:unfolded-incoming}. Each term contains the discarded force or $\del_t C_A$, or their variations, by~\autoref{lem:linearized-wall-remainder}, \autoref{prop:linear-gravity-protected} and~\autoref{prop:linear-symmetry-protected}. The fixed shifts are covered by~\eqref{eq:angular-uniform-variation}. {The discarded brackets are evaluated at the current time, when $\hsub(t)\gtrsim D^{1/3}$, even if the entrance was in an earlier radial interval.}
\item In the transition region $|v|\geq\mu/2$, so differentiating the quotient for $\operatorname{sgn}(v)\mu-v$ and the cutoff in~\eqref{eq:unfolded-cutoff} preserves the factor $e^{-2z}$ up to polynomial costs and one variation.
\item {On the remaining region, where all heights are at least $\hsub/4$, every term of the acceleration contains an exponentially small bracket. Here $\hsub\gtrsim D^{1/3}$ at the observation time.}
\eei
Finally, writing $B_\perp$ for the projection of $B$ and $N(B_\perp)=B_\perp/|B_\perp|$, we have
\be
 |\partial_\xi\del_t N(B_\perp)|\lesssim
 |B_\perp|^{-1}|\partial_\xi\del_t B_\perp|+|B_\perp|^{-2}|\partial_\xi B_\perp|\,|\del_t B_\perp|.
\ee
\ese
Both terms decay exponentially since $|B_\perp|\asymp L^{-1}$ and the unfolding matrices cost only powers of $D$ by~\autoref{prop:unfolded-cap}. No derivative of a matrix product occurs.

\vskip.2cm
\noindent{\bf 4.} \emph{Continuation of the intermediate solutions.}
We first establish the deterministic continuation used along the path of data. We use only the estimates of~\autoref{thm:cusp-closure}, not the present angular comparison or its consequence for probabilities. Let $\lambda_c$ be either $2$ or $3/2$, and follow any datum of Step~1 until the first contact on the reference line labelled $x_*$ with the central level $m(\va)=\lambda_c\fsub(\vatot)$, where $m(\va)$ means the least half sum of distinct wall heights. We claim that no other required test can stop this construction first.

We fix $\Xi_{\ve}$ strictly above the initial frame bounds, and set $\ell(t)=n(1+\Xi_{\ve})e^{-(n-1)\hsub(t)}$ and $r(t)=3\int_t^\infty\ell(v)\,dv$, as in~\eqref{eq:prescribed-spatial-radius}. The domains are the balls of radius $2r(t)$ in the fixed reference metric, with common prescribed center $x_*$. They are contained in the common initial-data neighborhood and regular from the outset for large $L$, since $r(t_0)\to0$ and the centers lie in the prescribed compact interior region. The radius is positive, smoothly decreasing and bounded below on every finite time interval. The bootstrap speed bound is $2\ell(t)$, and
\be
 -\del_t(2r(t))=6\ell(t)>2(2\ell(t)).
\ee
Hence the lateral boundary has a strict spacelike margin, uniformly on any finite time interval, the center is timelike, and the domains have a prescribed regular continuation. We use the enlarged frame bound $\Xi_{\ve}^+=2(1+\Xi_{\ve})-1$ for the bootstrap on the doubled balls. Steps~5 and~6 of~\autoref{thm:cusp-closure} strictly improve it to the smaller frame bound. It gives a speed bound $\ell$ on the doubled balls. The domain of dependence argument of~\autoref{sec:rolling-existence} applies with this slack, including at a restart. No spatial domain for an intermediate solution is borrowed from either endpoint solution.

Here are the first-failure checks before the central level is reached. All the inequalities start strictly by the initial conditions along the paths of Step~1.
\bei
\item On the whole ball impose the bootstrap ridge threshold $5\fsub(\vatot)/4$. It implies~\eqref{eq:rolling-strengthened} with $\vartheta=4/5$. Step~2 of~\autoref{thm:cusp-closure} bounds the spatial oscillations of the wall heights and $\fsub(\vatot)$ by $Ce^{-b(2+t)^{1/6}}$. The central level is at least $3\fsub/2$, leaving a positive margin over $5\fsub/4$ on the ball since $\vatot\gtrsim\sqrt{2+t}$, $\fsub'$ is bounded and $\fsub(y)\to\infty$. The normalized position bound follows on the whole ball from~\autoref{lem:position-growth} and the strict power condition~\eqref{eq:strong-ridge-position} or the logarithmic choice: in each case $c_n\fsub(y)/y^{(1-2\delta)/(1+2\delta)}\to\infty$. It therefore has a strict margin for large $L$, without an additional central position test.
\item Impose the compression margins with $\vartheta=4/5$ and the bootstrap lower bounds $|C_A|\geq c_0/2$ for all walls. Compression is strictly improved by~\autoref{prop:strict-compression}, uniformly after fixing $c_{\rm comp}$ sufficiently small. The squeezing estimates in Step~2 give $e^{\hstop}|\vbtot|=o_L(1)$ on the ball. The sufficient condition~\eqref{eq:wall-height-sufficient}, valid up to the first possible zero starting with positive heights, excludes such a zero. The radial bounds and $1/8<Y<2$ of the same step give strict radial increase and $\rho^2\asymp2+t$. {By~\eqref{eq:wall-total-variation-selected} the total variation of each $C_A$ is $\Obig((2+t_0)^{-1/2+2\delta})$ on every normal line, including an unfinished bounce. This strictly improves the lower bound $c_0/2$.} Since $e^{-\hstop(t_0)}=o_L(1)$, the second coefficient alternative in~\eqref{eq:rolling-strengthened} holds strictly.
\item The pointwise, energy and frame bootstrap bounds are improved by Steps~2, 5 and~6 of~\autoref{thm:cusp-closure}, including the new orders at a jump of $\Kmax$. The incoming speed at a reached entrance is bounded from below by~\autoref{cor:uniform-entry} and Step~2 of that theorem, including on the entire starting ball. Its relative spatial and linearized bounds~\eqref{eq:incoming-log-speed} and~\eqref{eq:incoming-linear-speed} are conclusions of the same theorem at a sufficiently small polynomial radius. The constants for these linearized relative bounds are allowed to depend on the fixed $L$; they are not the constants in~\eqref{eq:angular-uniform-variation}. The relative bounds are evaluated retrospectively when a next entrance is reached, so there is no independent failure to test for an entrance that the stopped trajectory never reaches. In particular these bounds {are needed neither for the nonlinear estimates nor for Step~{\bf 2} above.}
\eei

These checks apply on the interval preceding the first possible failure. At a finite endpoint distinct from central contact the margins remain strict. Indeed the bootstrap bounds, on a finite interval, provide through order two the bounds~\eqref{eq:finite-geometric-test} by metric reconstruction. The physical metric and its inverse are bounded for this fixed finite interval, not uniformly as $L$ increases. The positive limiting radius, spacelike margin and regular continuation of the fixed balls were checked above. Thus~\autoref{prop:two-restart} extends the solution, with its Gevrey regularity, and the local continuity of the fields and the improved margins exclude a first loss. At a jump of the cutoff the trace argument of Step~6 supplies the additional orders. Therefore the only possible first stop of this prescribed construction is the selected central contact. The same deterministic argument, for either value of $\lambda_c$, applies independently to every datum of the path. In particular it is available before any comparison of their unfolded directions.

We now take $0<2\kappa<\sigma_*$, decreasing $\sigma_*$ to cover~\eqref{eq:direction-drift}, and suppose $|\theta-\widetilde\theta|\leq e^{-\kappa D^{1/3}}$. To handle different initial radii we compare the solutions along the whole path at a common radial interpolation parameter $0\leq x\leq1$ defined by
\bse
\be
 \rho(t(x,\xi),x_*)^2=(1-x)\rho_0(\xi)^2+x(2D)^2 .
\ee
Since $|\rho_0-c_nL|\leq1$ and $c_n/2<c<c_n$, one has $2D>\rho_0$ for all the paths. This starts at $t_0$ for every datum. Since $\del_t\rho^2=2Y$ and $Y>1/8$, the times are bounded by $CD^2$. Local existence, the strict initial margin and continuity on the compact path give a positive common interval of $x$ before the weaker level $\lambda_c=3/2$ is reached, for each fixed $L,D$. On every such common interval differentiation at fixed $x$ gives
\be
 2Y\,\partial_\xi t=(1-x)\partial_\xi(\rho_0^2)+2G(\va,\va') .
\ee
Here $\va'$ is evaluated at fixed time. The initial derivative of $\rho_0^2$ is at most $CL$ in the unit-speed parametrization. The radial bound, causality and Step~2 above bound $|\partial_\xi t|$ and the derivative at fixed $x$ of every half sum minus $3\fsub(\vatot)/2$ by $C\exp(CD^{2\delta}\log D)$, using the boundedness of $\fsub'$. Integrating along the initial path, the change from the solution corresponding to the first initial parameter is bounded by
\be
 CL^{-1}e^{-\kappa D^{1/3}}\exp(CD^{2\delta}\log D)=o_L(1)
\ee
\ese
uniformly for $D\geq cL$ by~\eqref{eq:position-exponents}. For that solution every half sum exceeds the weaker threshold by at least $\fsub/2$ even at its contact with the selected band, since it reaches $2D$ before or at the selected contact. On the common interval all intermediate solutions therefore have a strict central margin: the minimum gap is at least $\frac12\inf_{y\geq c' L}\fsub(y)-o_L(1)>0$ with some fixed $c'>0$ by the radial and compression bounds. This comparison uses only the physical fields, independently of the unfolding or the number of reflections.

We denote the supremum of common radial interpolation parameters by $x_{\rm sup}$, distinct from the spatial center $x_*$. If $x_{\rm sup}<1$, for every path parameter the increasing time $t(x,\xi)$ has a finite limit as $x\uparrow x_{\rm sup}$, since it is bounded by $CD^2$. The strict gap just proved persists at the endpoint by continuity. The deterministic continuation established above then extends that solution past the endpoint while satisfying the weaker ridge margin. Local continuous dependence on the finite regular slabs of this extended solution and the strict radial increase give an extension past $x_{\rm sup}$ for every path parameter in a neighborhood of the chosen one. The matching of coordinates and domains is guaranteed by uniqueness on the common prescribed shrinking balls. A finite subcover of the compact parameter interval yields a common positive increase of $x_{\rm sup}$, a contradiction. This argument also includes the endpoint $x=1$ by continuation and continuity. Thus the entire path reaches $2D$ in the weaker regime. No uniform local lifetime as $D$ or $L$ increases is required, and no conclusion about the angular laws enters the argument.

\vskip.2cm
\noindent{\bf 5.} \emph{Comparison and summation of angular increments.}
For a shell boundary $H$ we let $t_H$ be its first hitting time. On the initial shell only, we use $t_D=t_0$ by convention. Since $\del_t\rho^2=2Y>0$, the hitting times of fixed radii are locally differentiable along the regular family furnished by Step~4. Differentiating the integral of $\del_t\omega$ in physical time, we obtain
\bse
\be
 \partial_\xi\Delta_D
 =\int_{t_D}^{t_{2D}}\partial_\xi\del_t\omega\,dt
   +(\del_t\omega)(t_{2D})\,\partial_\xi t_{2D}
   -(\del_t\omega)(t_D)\,\partial_\xi t_D .
\ee
For a fixed radius $H$, $Y\partial_\xi t_H=G(\va,\va')$, and the derivative of the initial time vanishes. The interval has length at most $CD^2$. Applying~\eqref{eq:angular-uniform-variation} and~\eqref{eq:angular-fixed-time-drift} to both endpoint terms and the integral, we obtain
\be
 |\partial_\xi\Delta_D|\leq C\exp(-\sigma_* D^{1/3}+C D^{2\delta}\log D).
\ee
The local formulas in Step~3 agree on overlaps. We consider the two cases of separation of the initial parameters.
\bei
\item If $|\theta-\widetilde\theta|\leq e^{-\kappa D^{1/3}}$, we integrate this bound along the path furnished by Step~4, without summing errors over reflection sequences. Since $2\delta<1/3$ and $2\kappa<\sigma_*$, the length estimate of Step~1 yields~\eqref{eq:angular-increment-pair}.
\item For larger separations, the absolute increment estimate~\eqref{eq:direction-drift} divided by the separation gives the same conclusion.
\eei

For two histories reaching the shell $D$, the comparison uses only the completed radial intervals preceding $D$. Both trajectories reach their upper endpoints, even if one stops at the first radius of $D$ during a bounce. Thus~\eqref{eq:angular-increment-pair} applies to every increment in the telescoping sum. By Step~{\bf 1}, $\omega_{cL}=\omega_0$ and the initial lower Lipschitz constant is uniform. Its loss is at most
\be
 C\sum_{j\geq0}\exp\bigl(-\kappa(2^jcL)^{1/3}\bigr)=o_L(1).
\ee
\ese
\vskip.2cm
\noindent{\bf 6.} \emph{Uniform mass of spherical caps.}
{For a fixed $D$ after the initial shell, the event of reaching $D$ includes first contact at $D$ itself. Indeed each such path continues locally in the weaker regime of Step~{\bf 4}. Parametrize the closed radial interval from $\rho_0$ to $D$ by $x\in[0,1]$ as in that step. On this neighborhood the gap $m(\va)-2\fsub(\vatot)$ varies continuously with the data, the center and $x$. Reaching $D$ before or at first contact means that the minimum gap on $[0,1-1/k]$ is positive for every integer $k\geq2$ and the gap at $1$ is nonnegative. These tests are Borel on the open set reaching $D$ with strict weaker separation. The direction there is continuous by Step~{\bf 3}. This justifies the restriction defining $\nu_D$, including paths that only touch the threshold.}
{For fixed noises} in all charts and fixed center the preimage of any cap of angular radius $r\leq1$ among surviving parameters has diameter $\lesssim r$, even across subcubes. {Indeed the parameter density on the union of the middle halves, before stopping, is $2^{n-2}/|Q|$ by the choice $\pi_i=l^{n-2}/|Q|$. Even if the preimage meets several cubes, it is contained in one parameter ball of radius $Cr$ whenever it is nonempty. Its original mass is therefore at most $C' r^{n-2}$ independently of the subdivision and of the fraction surviving to $D$.} Averaging over noises and centers gives $M_D(r)\lesssim1$ for these stopped laws. For the logarithmic choice we take $r=r_D$ and apply~\autoref{prop:log-band-angular}. For a power satisfying~\eqref{eq:strong-ridge-position}, the preceding argument used that power throughout, including on the intermediate paths. We apply~\autoref{prop:radial-ridge-comparison} {with any fixed $1/2<\chi<1-2\delta$ by~\autoref{prop:phase-comparison}}. Since $1-\gamma\leq1/2$, the comparison errors are of lower order in~\eqref{eq:radial-ridge-cost}, including the logarithm for $n=4$.
\end{proof}

{The argument for $n=3$ in~\autoref{prop:lamantin-concentration} below likewise keeps the original mass of the paths reaching a radial level. The arc estimate~\eqref{eq:lamantin-arc} controls the direction alone. To count small values of the other wall coefficient at exit, one needs a variation along a level set of that direction, as in~\eqref{eq:angle-output-jacobian}, or an estimate of the widths of the exit sets at fixed corrected direction as in~\autoref{prop:lamantin-secant-cost} below.}

\section{Probabilistic selection of observers in dimensions \texorpdfstring{$4\leq n\leq9$}{4 to 9}}
\label{sec:observer-selection}

\subsection{Selection of spatial centers}
\label{subsec:local-rolling-law}

{For $4\leq n\leq9$, \autoref{thm:cusp-closure} allows continuation up to the first contact with a ridge. The coefficient bounds persist up to that time. In~\autoref{thm:local-rolling-law} below we use~\autoref{prop:angular-increment-comparison} to select one law of vacuum data and a large set of spatial centers for the same datum. A center specifies a limiting position, whereas the initial position of a timelike geodesic also depends on its momentum. We pass from centers to geodesics by conservation of Liouville volume in~\autoref{prop:liouville-surviving-centers} below, establish their Kasner geometry in~\autoref{cor:geodesic-rolling-law} below and estimate their fraction in a fixed ball in~\autoref{cor:local-observer-fraction} below.}

We fix the Gevrey order $s$ and choose a seed order $s_{\rm seed}\in(1,s)$. The strict gap gives a common initial radius at order $s$ after projection by~\autoref{cor:common-start}. We estimate the mean fraction of excluded centers under an auxiliary mixture, then transfer positivity to one conditioned Gaussian law.

\begin{theorem}[A large fraction of spatial centers admitting rolling developments]\label{thm:local-rolling-law}
Let $4\leq n\leq9$, $1<s_{\rm seed}<s<2$ and $0<\alpha<1$. Fix a closed ball $K$ of positive volume compactly contained in the common initial region of~\autoref{cor:common-start}, and let $\nu$ be the normalized reference volume on $K$. Use~\eqref{eq:single-ridge-law} and~\eqref{eq:common-switching} with $c_{\rm comp}$ sufficiently small, $e^{\hstop(t)}=1+\log(2+t)$ and $\delta$ as in~\eqref{eq:position-exponents}. Take either
\bei
\item the power law with $(1-2\delta)/(1+2\delta)<\gamma<1$, or
\item the logarithmic law {with $\beta>2$ for $n=4$ and $\beta>1$ for $5\leq n\leq9$.}
\eei
For every sufficiently large $L$ one can choose a single Gaussian seed law, conditioned as in~\autoref{cor:common-start} and projected onto the vacuum constraints as in~\autoref{def:projected-measure}. The choice may depend on $L$ and $\alpha$.

With positive probability the same projected datum admits pointed $s$-Gevrey rolling developments for all $t\geq t_0$ at the centers of a measurable set $E\subset K$ with $\nu(E)>\alpha$. The developments agree on overlaps in the billiard gauge. One has the nonlinear estimates of~\autoref{thm:cusp-closure} and, for the compatible variations specified there, its linearized estimates.
\end{theorem}
We normalize the mixture once and keep the original mass of the paths reaching each scale.
\phantomsection\label{rates:use:22232}

\begin{proof}
\noindent{\bf 1.} \emph{Continuation up to the first ridge contact.}
We use the deterministic argument in Step~4 of the proof of~\autoref{prop:angular-increment-comparison}. We first fix the reference geometry, the uniform initial bounds and the Gevrey radius, then choose $\Xi_{\ve}$ strictly above the bounds for both initial frame matrices. We take $c_{\rm comp}$ small enough for~\eqref{eq:strict-compression-input}, allowing the margin $\vartheta=4/5$. We fix the energy constants and $\delta$ as in Step~1 of the proof of~\autoref{thm:cusp-closure}, where the exponent $\alpha$ is distinct from the fraction in the present theorem. We then choose the thickness as in the statement and finally take $L$ large in~\eqref{eq:balanced-scales}. For both choices the switching level is the same. The compression rate is determined by $\hcomp=\fsub^{-1}(\hsub)$ and includes the logarithmic factor in the second case. The speed and spatial radius in~\eqref{eq:prescribed-spatial-radius} are
\be
 \ell(t)=n(1+\Xi_{\ve})e^{-(n-1)\hsub(t)},\qquad
 r(t)=3\int_t^\infty\ell(v)\,dv .
\ee
The frame, the initial slice and these radii are common to all centers and all data on the comparison paths. At fixed centers we start with $\Xi_{\ve}^+=2(1+\Xi_{\ve})-1$, giving speed bound $2\ell$ and radius $2r$, with $-(2r)'=6\ell>4\ell$. Since $\ell$ is integrable, for large $L$ $2r(t_0)$ is below both the reference injectivity radius near $K$ and the distance from $K$ to the boundary. The initial margin $\vartheta=1/2$ of~\autoref{cor:common-start} is strict for $\vartheta=4/5$. In particular every half sum of distinct wall heights is initially comparable to $L$, whereas $\fsub(\vatot)=o(L)$.

As in~\eqref{eq:first-central-ridge}, $\sigma=\infty$ means only that no central contact has been observed. Let $t_{\rm stop}$ be the supremum of the times up to which the solution exists with strict central separation and all the continuation tests in force, including $|C_A|\geq c_0/2$ on the doubled balls. We use the central level $2\fsub$ for selection and $3\fsub/2$ on intermediate paths. We verify the following bounds before $t_{\rm stop}$, without using any probability estimate.
\bei
\item \emph{Ridges and position.} By~\autoref{lem:position-growth} and~\eqref{eq:strong-ridge-position}, the ridge margin on the ball implies~\eqref{eq:position-growth} strictly for large $L$. Indeed $\fsub(y)/y^{(1-2\delta)/(1+2\delta)}\to\infty$ in both cases since every positive power dominates a fixed power of $\log y$. Thus~\autoref{thm:cusp-closure} applies on each preceding interval. Its polynomial derivative bounds, boundedness of $\fsub'$ and the decay of $r$ give oscillations of the wall heights and of $\fsub(\vatot)$ of order $e^{-c(2+t)^{1/6}}$. Even the smaller central factor therefore leaves a strict margin over $5/4$ throughout the ball, up to central contact.

\item \emph{Compression and persistence.} By~\eqref{eq:strict-compression-input}, $16y\max(\del_t\hcomp,\hcomp/t)<1$ on the range $y\fsub(y)\leq M(2+t)$ specified there. Indeed $y\lesssim(2+t)^{2/3}$ and for our two thicknesses $\hcomp+t\del_t\hcomp=o((2+t)^{1/3})$. By~\autoref{prop:strict-compression} and Step~2 of the proof of~\autoref{thm:cusp-closure}, both compression inequalities improve strictly on every normal line, $1/8<Y<2$ and $\rho^2\asymp2+t$. Hence $\rho$ increases strictly and causality gives~\eqref{eq:rolling-hyperbolic-speed}. Since $e^{\hstop}|\vbtot|=o_L(1)$, \eqref{eq:wall-height-sufficient} excludes a first zero of a wall height.

{The bound~\eqref{eq:wall-total-variation-selected} gives total variation at most $C(2+t_0)^{-1/2+2\delta}<c_0/2$ for each $C_A$ up to the observation. It uses the entrance times of the center for the entire doubled ball. In particular there is no need to compare the times when neighboring trajectories cross a moving threshold. Since $|C_A(t_0)|>c_0$ and $e^{-\hstop(t_0)}\to0$, both the fixed lower bound and the all-wall alternative in~\eqref{eq:rolling-strengthened} hold strictly.}

\item \emph{Derivatives and frame.} The same steps improve the pointwise and energy bounds. At a jump of $\Kmax$ the energy trace from the left controls the newly required derivatives. Both frame matrices differ from their initial values by $o_L(1)$, so $\Xi_{\ve}$ and the smaller speed bound $\ell$ hold even on the doubled balls. The estimates~\eqref{eq:incoming-log-speed} and~\eqref{eq:incoming-linear-speed} are conclusions at entrances actually reached. They require no test at a future entrance. The smaller Gevrey radius allowed for the variation leaves the spatial radius unchanged. The constants for the variation may depend on $L$, whereas the uniform estimate~\eqref{eq:angular-uniform-variation} is proved separately.

\item \emph{Continuation.} If $t_{\rm stop}<\infty$, the limiting balls are regular and have positive radius. For fixed $L$ on this finite interval, the frame bounds and the bounds through order two from~\autoref{lem:standard-to-pointwise-rolling} give~\eqref{eq:finite-geometric-test}, including the bounds for the reconstructed metric and its inverse. The strict speed margin permits the Gevrey restart of~\autoref{prop:two-restart}. The solution is thus defined at the endpoint, where the preceding improvements still hold. Unless the central level is attained there, all tests persist beyond it.
\eei
Consequently a finite stop is an included central contact. For the selection level, $\sigma=\infty$ now implies existence on the doubled tube for all future billiard times with strict central separation.

\vskip.2cm
\noindent{\bf 2.} \emph{Agreement on overlaps.}
We project once on the common initial region. A causal curve traced back from an overlap cannot have a first exit from either tube before reaching $t_0$. Between $t$ and $v<t$ its displacement in the reference metric is at most $2\int_v^t\ell$, while each radius increases by $6\int_v^t\ell$. Uniqueness in the domain of dependence with the same harmonic time, transported coordinates and initial frame gives equality of the fields on the overlap. We thus obtain one spacetime for all selected centers of a given datum.

\vskip.2cm
\noindent{\bf 3.} \emph{Probability of first contact.}
{We use the restriction to the middle halves made in Step~{\bf 1} of~\autoref{prop:angular-increment-comparison}. The cube, the parameter and the noise are sampled only once, before the evolution. The same projected datum serves for all centers and all radial intervals.} We denote by $\mathbb P$ the resulting probability with an independent center of law $\nu$. At every radial scale we restrict this measure to the paths reaching that scale, keeping their original mass.

Choose $c_n/2<c<c_n$. Since $|\rho_0-c_nL|\leq1$, the initial radius belongs to $[cL,2cL)$ for large $L$. We start there at $t_0$ with the initial direction. Strict radial increase assigns each first contact to just one interval $[D,2D)$, $D=2^jcL$, $j\geq0$. We may enlarge these intervals to closed intervals in the geometric estimates. Here $P$ denotes the fixed hyperbolic point of~\autoref{prop:phase-comparison}. The alignment $|\va(t_0)-\rho_0P|\leq1$ and Step~1 give the bounded phase and comparison error $\lesssim D^{-\chi}$ of that proposition, {for any fixed $1/2<\chi<1-2\delta$}. The second conclusion of~\autoref{prop:angular-increment-comparison} gives $M_D(r_D)\lesssim1$ for \emph{all} these intervals, uniformly in $L,D$ and the center.
\bei
\item For the power law we take $r_D=D^{-\chi}\min(1,L/D)$. By~\eqref{eq:radial-ridge-cost} in~\autoref{prop:radial-ridge-comparison} we obtain
\be
 \mathbb P(\sigma<\infty)\lesssim
 \begin{cases}
 L^{-(1-\gamma)/(1+\gamma)}+L^{-\chi}(1+\log L),& n=4,\\
 L^{-(1-\gamma)}+L^{-\chi},&5\leq n\leq9.
 \end{cases}
\ee
\item For the logarithmic thickness we take $a_D=(\log D)^{-\beta}$ and $r_D=a_D\min(1,L/D)$. In~\autoref{prop:log-band-angular} the costs are bounded by a constant times $a_D^{1/2}$, $a_D\log(1/a_D)$ and $a_D$ for $n=4$, $n=5$ and $6\leq n\leq9$, respectively. {By~\autoref{prop:angular-increment-comparison}, $M_D(r_D)$ is uniformly bounded on all reached intervals. Summing each of the three costs over $D=2^jcL$ as in~\eqref{eq:log-cone-sum} gives}
\be
 \mathbb P(\sigma<\infty)\lesssim
 {\begin{cases}
 (\log L)^{1-\beta/2},& n=4,\\
 (\log L)^{1-\beta}\log\log L,& n=5,\\
 (\log L)^{1-\beta},&6\leq n\leq9 .
 \end{cases}}
\ee
\eei
{In particular, for either law the first-contact probability tends to zero as $L\to\infty$. All the bounds concern the same random initial datum. No independence of contacts in different intervals is used.}

\vskip.2cm
\noindent{\bf 4.} \emph{Selection under a single law.}
For a projected datum $q$, including its reconstructed fields in the common gauge, put $f(q)=\nu\{y\in K:\sigma(q,y)=\infty\}$. We use the Borel space of prepared data in a separable Sobolev space of sufficiently high order. For each positive integer $j$, existence with strict central separation through $t_0+j$ is relatively open in the pairs $(q,y)$ by continuous dependence on the compact time interval, the interior margin of the initial region and the strict speed margin. The other tests are covered by Step~1. Intersecting over $j$ gives precisely the surviving pairs, so $f$ is measurable. Fubini's theorem and Markov's inequality, as in~\autoref{prop:positive-centers}, give
\be
 \mathbb E(1-f)=\mathbb P(\sigma<\infty)=o(1),
 \qquad
 \mathbb P(f\leq\alpha)\leq\frac{\mathbb E(1-f)}{1-\alpha}.
\ee

Choose $L$ large enough that $\mathbb E(1-f)<1-\alpha$. Then $\{f>\alpha\}$ has positive mass in at least one component of the mixture. The restricted law in that component is absolutely continuous with respect to the corresponding conditioned seed law by~\autoref{lem:angular-patch-law} and the restriction in Step~3. Absolute continuity passes to the projection. Since the event depends only on the reconstructed datum, it has positive probability under that single projected law, which we use in~\autoref{cor:geodesic-rolling-law} below. This gives no uniform lower bound for its probability under that law.
\end{proof}

\Needspace{12\baselineskip}
\subsection{From spatial centers to timelike geodesics}
\label{subsec:finite-liouville}
In one spacetime we transport {a closed ball of spatial covectors over each surviving center} back to the initial slice. The resulting sets need not be nested as the final time increases. We use their limit superior to select initial conditions for complete intervals of billiard time. In canonical coordinates $(x^i,p_i)$ the Liouville volume is {$d\lambda=dx\,dp$}. Distances and covector lengths refer to the fixed metric $g_{\ehat}$ and its dual.

\begin{proposition}[Liouville volume and the limiting positions and momenta of geodesics]\label{prop:liouville-surviving-centers}
Let $E$ be a compact set of positive reference volume. Let $\ell$ be positive, continuous and integrable on $[t_0,\infty)$ and $r(t)=3\int_t^\infty\ell$. Suppose the closed reference balls of radii up to $2r(t_0)$ about $E$ are regular and contained in a common relatively compact coordinate region, with $2r(t_0)$ below the reference injectivity radius there. Suppose smooth developments in the billiard gauge agree on overlaps of the tubes $B_{g_{\ehat}}(y,2r(t))$, $y\in E$. Assume that all causal curves parametrized by billiard time have spatial speed at most $\ell(t)$ in $g_{\ehat}$. Along future unit timelike geodesics assume $|\dot p|\leq k_p(t)(1+|p|)$ for the canonical spatial covector in coordinate norm, with a common $k_p\in L^1([t_0,\infty))$.

{For $M>0$ let $D_M(E)$ consist of the closed cotangent balls of radius $M$ over $E$. There is a Borel set $A_M$ of initial phase points of Liouville volume $M^n|B_1^n|\,\vol_{g_{\ehat}}(E)$ whose future unit timelike geodesics exist for all $t\geq t_0$. On $A_M$ the limiting position and momentum define a map into $D_M(E)$ which sends Liouville volume on $A_M$ to Liouville volume on $D_M(E)$. For each such geodesic one denotes its limiting position by $y\in E$.} The observer tube of radius $r(t)$ lies inside the tube of radius $2r(t)$ about $y$, has spacelike lateral boundary and contains the causal past of the worldline down to $t_0$ in the common development. Here $|B_1^n|$ is the Euclidean volume of the unit ball.
\end{proposition}
\phantomsection\label{rates:use:22311}
\begin{proof}
\noindent{\bf 1.} \emph{The geodesic Hamiltonian and bounds for momenta.}
By~\eqref{billiard-time-gauge} and~\eqref{gK-expr}, the mass shell equation is $-e^{2\vatot}p_t^2+\sum_i e^{2\va^i}p(\ve_i)^2=-1$. On the future branch $dt/d\tau=-e^{2\vatot}p_t=e^{2\vatot}H>0$, where $\tau$ is proper time. Dividing the spacetime Hamilton equations by $dt/d\tau$ and differentiating the constraint implicitly gives
\bse
\bel{eq:observer-hamiltonian}
 H=-p_t=\Bigl(e^{-2\vatot}+\sum_i e^{2(\va^i-\vatot)}p(\ve_i)^2\Bigr)^{1/2},
 \qquad \dot x=\partial_p H,\qquad \dot p=-\partial_x H .
\ee
The functions $p(\ve_i)$ depend on $x$ through the frame. We differentiate at fixed $p_i$. Since $H$ is the Euclidean length of the nonzero vector with components $e^{-\vatot}$ and $e^{\va^i-\vatot}p(\ve_i)$, the length of its derivative bounds $|\partial_x H|$ without division by a small lapse.

For $t_{\rm f}>t_0$, we prescribe {$(x(t_{\rm f}),p(t_{\rm f}))\in D_M(E)$ and write $y=x(t_{\rm f})$}. As long as the trajectory remains in the tube, Gronwall's inequality backwards in time gives
\be
 1+|p(t)|\leq(1+|p(t_{\rm f})|)\exp\Bigl(\int_t^{t_{\rm f}} k_p(v)\,dv\Bigr)\leq {C_M} .
\ee
\ese
Here {$C_M$} is independent of $t_{\rm f}$ by equivalence of the coordinate and reference norms on the compact region.

\vskip.2cm
\noindent{\bf 2.} \emph{Transport of cotangent balls to the initial slice.}
Up to a possible first exit towards the past we have
\bse
\bel{eq:observer-backward-distance}
 d_{\ehat}(x(t),y)\leq\int_t^{t_{\rm f}}\ell(v)\,dv\leq r(t)/3 ,
 \qquad t_0\leq t\leq t_{\rm f} .
\ee
This excludes such an exit. On each finite slab $r$ has a positive minimum and the lapse is positive. The distance margin and the momentum bound keep the lifted curve in a compact subset of the domain of the Hamiltonian field. Thus the solution extends back to $t_0$.

We denote by $A_{t_{\rm f}}$ the image at $t_0$ of {$D_M(E)$} at $t_{\rm f}$. The strict margin gives a $C^1$ flow on a neighborhood of this compact set. Agreement on overlaps and uniqueness make it injective. Its Jacobian is one even for this time-dependent Hamiltonian, since the divergence is $\sum_i(\partial_{x^i}\partial_{p_i}H-\partial_{p_i}\partial_{x^i}H)=0$. The linear map $p\mapsto g_{\ehat}^{-1/2}p$ takes the dual unit ball to the Euclidean unit ball. {The cotangent ball of radius $M$ thus has coordinate volume} ${M^n}|B^n_1|\sqrt{\det g_{\ehat}}$. Hence $A_{t_{\rm f}}$ is compact and
\be
 |A_{t_{\rm f}}|_{\rm Liouv}={M^n}|B^n_1|\,\vol_{g_{\ehat}}(E)>0.
\ee
By~\eqref{eq:observer-backward-distance} all these sets lie over the closed $r(t_0)/3$-neighborhood of $E$ with $|p|\leq {C_M}$. {All the images thus lie in one compact set of finite volume.}
\ese

\vskip.2cm
\noindent{\bf 3.} \emph{One geodesic for all future times.}
The images need not be nested. For $t_{{\rm f},j}=t_0+j$, the Borel sets $\bigcup_{j\geq k}A_{t_{{\rm f},j}}$ decrease with $k$ and the first has finite measure. Continuity from above gives
\bel{eq:observer-limsup}
 {A_M=\bigcap_{k\geq1}\bigcup_{j\geq k} A_{t_{{\rm f},j}},\qquad
 \lambda(A_M)=\lim_{k\to\infty}\lambda\Bigl(\bigcup_{j\geq k} A_{t_{{\rm f},j}}\Bigr)
 \geq\lambda(D_M(E)).}
\ee
We use actual membership for infinitely many $j$, without taking closures of the unions. For any one of these initial phase points the finite geodesics start with exactly the same position and momentum. By uniqueness they agree on every common time interval and define a single geodesic for all $t\geq t_0$. Its speed is integrable, so $x(t)$ has a limit $y$. Along the selected subsequence $x(t_{{\rm f},j})\in E$, hence $y\in E$. {Passing to this limit in~\eqref{eq:observer-backward-distance} gives $d_{\ehat}(x(t),y)\leq r(t)/3$. Thus the ball of radius $r(t)$ about $x(t)$ lies in the ball of radius $4r(t)/3$ about $y$.} At the regular boundary the derivative of the distance from a future causal curve to the moving center has absolute value at most $2\ell$. Subtracting $r(t)$ gives a strictly positive derivative since $-r'=3\ell$. The boundary conormal is therefore timelike and no past causal curve from the interior can cross the boundary. This proves both conclusions about the smaller tube within the common development.
\vskip.2cm
{\noindent{\bf 4.} \emph{Liouville volume at the limit.}
\bse
On $A_M$ the bound $1+|p(t)|\leq C_M$ holds for every $t$ by Step~{\bf 1} along the same subsequence. Thus $|\dot p|\leq C_M k_p$ is integrable. The phase maps $\mathcal G_t$ from $t_0$ to $t$ converge on $A_M$ to a Borel map $\mathcal G_\infty$ with values in the closed set $D_M(E)$. For every nonnegative continuous function $\psi$ of compact support in the coordinate phase space, finite-time injectivity and conservation of volume give
\be
 \int_{A_M}\psi(\mathcal G_\infty)\,d\lambda
 =\lim_{j\to\infty}\int_{\mathcal G_{t_{{\rm f},j}}(A_M)}\psi\,d\lambda
 \leq\int\psi\,d\lambda .
\ee
Indeed at each finite time the flow is defined on an open neighborhood of $A_M$ by continuous dependence, and the limit follows by dominated convergence. The image measure is therefore dominated by $\lambda$ restricted to $D_M(E)$. By~\eqref{eq:observer-limsup} its mass is at least $\lambda(D_M(E))$. Consequently, without any injectivity assumption on the limiting map, we have
\bel{eq:observer-final-volume}
 (\mathcal G_\infty)_*\bigl(\lambda|_{A_M}\bigr)=\lambda|_{D_M(E)} .\qedhere
\ee
\ese
\par}
\end{proof}

{\paragraph{Sets of limiting positions of zero volume.}
The same hypotheses on the tubes give a useful converse for any Borel set $E$ in the coordinate region. Let $A$ consist of \emph{all} initial phases whose geodesics exist for all billiard times in the common development and have a limiting phase in $D_M(E)$. This set is Borel by finite-time continuity and the Cauchy criterion at rational times. For every nonnegative continuous compactly supported $\psi$, Fatou's lemma and finite-time volume preservation give
\bel{eq:all-limiting-phases}
 \int_A\psi(\mathcal G_\infty)\,d\lambda
 \leq \liminf_{j\to\infty}\int_A\psi(\mathcal G_{t_0+j})\,d\lambda
 \leq \int\psi\,d\lambda .
\ee
The image measure is supported on $D_M(E)$ in the sense that it assigns zero mass to its complement. Conversely, for each compact $F\subset E$ of positive volume,~\autoref{prop:liouville-surviving-centers} gives a subset of $A$ of volume $\lambda(D_M(F))$. Inner regularity therefore gives equality of the image measure with $\lambda|_{D_M(E)}$, also when $E$ is null. Taking the union over integer $M$ shows that a null set of centers can receive only a null set of initial phases with finite limiting momenta. In~\autoref{thm:lamantin-infinite-dimension} below the separate construction with prescribed limits establishes full Hausdorff dimension for such a set.}

\subsection{Timelike observers and their Kasner geometry}
\label{subsec:infinite-observers}
We apply the volume estimate to the centers selected in~\autoref{thm:local-rolling-law}. We first make the selection measurable jointly in the data and the initial phase point, then compare the geometry along each selected worldline with the Kasner and single-wall models of Part~\ref{part:1}.

\begin{theorem}[Probabilistic selection and Kasner geometry of timelike observers]\label{cor:geodesic-rolling-law}
Let $4\leq n\leq9$ and $1<s_{\rm seed}<s<2$. Fix the ball $K$, the fraction $0<\alpha<1$ and the single projected law selected in~\autoref{thm:local-rolling-law}. With positive probability in the initial datum the following conclusions hold.
\bei
\item For each such datum, a set of initial phase points of Liouville volume greater than $\alpha |B^n_1|\vol_{g_{\ehat}}(K)$ gives future unit timelike observers admitting pointed $s$-Gevrey rolling developments for all $t\geq t_0$, agreeing on overlaps. One obtains a positive fraction for every fixed initial probability measure equivalent to Liouville volume on the common phase region containing these points.
\item The proper time of each such observer is finite and the Kretschmann scalar is unbounded along its worldline. The Iwasawa frame and its dual converge to mutually dual bases in the spatial identification by the normal flow.
\item Within the common development the causal past of each worldline admits a locally finite open covering by approximate generalized Kasner domains and regions of comparison with single-wall solutions, including intervening symmetry bounces. There are infinitely many gravitational bounces. The reference velocities in adjacent epochs are related exactly by reflection in the intervening wall. After normalization one obtains~\eqref{intro-Kasner-jump} at a gravitational wall and a permutation at a symmetry wall. The physical velocities satisfy the corresponding estimates up to the comparison errors.
\eei
\end{theorem}
\phantomsection\label{rates:use:22394}
\begin{proof}
\noindent{\bf 1.} \emph{A measurable set of data and geodesics.}
The speed bound $\ell$ from the proof of~\autoref{thm:local-rolling-law} holds on every doubled tube. With $p$ fixed, the components used in~\eqref{eq:observer-hamiltonian} satisfy
\bse
\be
\aligned
 \partial_x e^{-\vatot}&=-e^{-\vatot}\partial_x\vatot,\\
 \partial_x\bigl(e^{\va^i-\vatot}p(\ve_i)\bigr)
 &=e^{\va^i-\vatot}\bigl(p(\partial_x\ve_i)+p(\ve_i)\partial_x(\va^i-\vatot)\bigr).
\endaligned
\ee
By~\eqref{inext-light}, $\vatot\geq\hcomp$ and the polynomial derivative bounds of~\autoref{thm:cusp-closure}, the length estimate for $H$ gives $|\dot p|\leq k_p(t)(1+|p|)$ with
\be
 k_p(t)=C(2+t)^m\bigl(e^{-\hcomp(t)}+e^{-(n-1)\hsub(t)}\bigr).
\ee
\ese
By~\eqref{eq:common-switching} the function $k_p$ is integrable. The constants are independent of time and the center and can be taken common on the compact set of data used below, at fixed $L$.

Condition the selected projected law on $\{f>\alpha\}$ and take its product with $\nu$. The surviving pairs have mass strictly greater than $\alpha$ under this product since $f>\alpha$ almost surely after conditioning. By inner regularity in the product of the separable Sobolev space and $K$, there is a compact set $\mathcal C$ of surviving pairs of mass greater than $\alpha$. Its fibers $E_q=\{y:(q,y)\in\mathcal C\}$ are compact. Fubini's theorem gives $\nu(E_q)>\alpha$ with positive probability, hence also with positive probability under the selected law before this last conditioning.

For each $j\geq1$ the triples $(q,y,p)$ with $(q,y)\in\mathcal C$ and $|p|_{g_{\ehat}^{-1}}\leq1$ form a compact set. Transport $(y,p)$ from $t_0+j$ back to $t_0$ with $q$ unchanged. The strict interior margin in~\eqref{eq:observer-backward-distance} allows finite-time continuous dependence first for the evolution and then for the geodesic equation. Uniqueness on overlaps identifies the local maps. Thus the image is compact, with fiber precisely $A_{t_0+j}(q)$ of~\autoref{prop:liouville-surviving-centers}. Taking a fiber commutes with the countable unions and intersections in~\eqref{eq:observer-limsup}. This gives a joint Borel set {whose fiber has volume exactly $|B_1^n|\vol_{g_{\ehat}}(E_q)$ by~\eqref{eq:observer-final-volume} with $M=1$.} Integrating its indicator against the fixed observer law gives a measurable fraction, positive whenever $\nu(E_q)>\alpha$. {At this stage equivalence of measures gives positivity. To obtain a fraction close to one we will also control the location of the transported set in phase space.} Raising the spacetime covector on the future mass shell identifies spatial covectors smoothly and bijectively with future unit timelike velocities, with smooth inverse.

\vskip.2cm
\noindent{\bf 2.} \emph{Rolling along the geodesic.}
By~\autoref{prop:liouville-surviving-centers} the observer tube lies strictly inside the doubled tube about the limiting center $y$ and has spacelike boundary. Each past-inextendible causal curve from the tube reaches the initial slice since it stays inside and extends to any earlier finite time by the speed bound and regularity there. Thus the initial slice is Cauchy. The conditions of~\autoref{def:rolling-region} hold with the same gauge and the prescribed radius. Indeed~\autoref{lem:standard-to-pointwise-rolling} gives~\eqref{equa-allbounds} through order two. By~\autoref{thm:cusp-closure}, $\Xi_{\ve}$ is bounded and $\Xi_{\va},\Xi_{\vS},R_\infty^{-1}$ are polynomially bounded. Both $\hcomp$ and $\hsub$ dominate $\log t$ by~\eqref{eq:common-switching}, giving~\eqref{eq:ibis-time-rate} and~\eqref{eq:inext-admissible-rates}. By~\eqref{equa-Phitwo} and~\eqref{eq:prescribed-spatial-radius}, $\Phi_2$ and $\Xi_{\va}r/R_\infty$ decay faster than any inverse power, uniformly from $t_0$ onwards. Taking $L$ sufficiently large therefore gives both bounds in~\eqref{eq:rolling-parameter-bounds} on every slice.

{The normal line through $y$ belongs to all the doubled balls. Letting the observation time increase in~\eqref{eq:wall-total-variation-selected} gives finite total variation of both frame matrices on this line. Their limits are mutually inverse by the matrix identity at each finite time.} Their differences between $x(t)$ and $y$ tend to zero since the reference minimizing segment is in the larger ball and $r(t)/3$ times the polynomial bound for their gradients tends to zero. Moreover, $d\tau/dt=e^{-2\vatot}/H\leq e^{-\vatot}\leq e^{-\hcomp}$ is integrable. By~\autoref{thm:rolling-inextendibility} the Kretschmann scalar is unbounded. By~\autoref{cor---inf-grav-boun} there are infinitely many gravitational bounces and the physical billiard velocity tends to zero.

\vskip.2cm
\noindent{\bf 3.} \emph{The reference velocities and their reflection law.}
We choose the velocities for all epochs from one null vector, resetting the reference positions at the start of each epoch. Along the normal line through $y$ we use the corrected unfolded velocity $B$ of~\autoref{prop:unfolded-cap}. At free times $B=U^{-1}\vb(t,y)$, where $U$ is the ordered product of reflections at preceding turns. During a bounce we use~\eqref{eq:unfolded-cutoff}, which agrees with this expression near both ends. The variation in~\eqref{eq:unfolded-variation} is summable over $D=2^jcL$. Its tail from $D$ onwards is $\Obig(e^{-cD^{1/3}})$. {The bound on $\sup|G(B,B)|$ in the same estimate tends to zero as $D\to\infty$, so $G(B_\infty,B_\infty)=0$.} With $P$ the fixed hyperbolic point, $-G(P,B_\infty)\asymp L^{-1}>0$ for fixed $L$, so $B_\infty$ is nonzero and future directed.

On the epoch starting at $t_{2q}$ we fix $b_{0,q}=U_{q-1} B_\infty$ where $U_{q-1}$ is the product for the $q-1$ completed passages. Each reflection preserves the future cone, so the total component is positive. Writing $S=2+t_{2q}$ for the time scale, we have $\rho(t_{2q},y)\asymp S^{1/2}$. At $D\asymp\sqrt S$ the exponential absorbs any fixed polynomial in $S$. The polynomial bound for $U_{q-1}$ in~\autoref{prop:unfolded-cap}, the tail estimate and the spatial oscillation bound~\eqref{equa-KDJ39} give
\be
 \sup_{x\in B_{g_{\ehat}}(y,2r(t_{2q}))}
 |\vb(t_{2q},x)-b_{0,q}|\lesssim e^{-cS^{1/6}}.
\ee
At the next entrance the correction in~\eqref{eq:unfolded-cutoff} vanishes, and the same comparison holds on the ball there. By~\eqref{eq:strict-compression} and~\autoref{cor:uniform-entry}, the total and incoming normal speeds have inverse polynomial lower bounds, so the incoming sign is preserved. By Step~2 of~\autoref{thm:cusp-closure} each complete passage has a unique turn. Thus $U_q=R_AU_{q-1}$ and $b_{0,q+1}=R_A b_{0,q}$ exactly. Normalizing each reference velocity by $p_i=b^i/b_{\rm tot}$ gives~\eqref{intro-Kasner-jump} for a gravitational reflection and a permutation for a symmetry reflection.

\vskip.2cm
\noindent{\bf 4.} \emph{Generalized Kasner domains and the intervening bounces.}
We take all switching times on the normal line through $y$. By~\eqref{eq:position-passage}, since $\delta<1/12$, the time from $t_{2q}$ up to any observation in the epoch or the following bounce is at most $CS^{7/5}$. Thus neither interval can continue indefinitely. Every fixed polynomial in the duration or the inverse incoming speed is absorbed by $e^{-cS^{1/6}}$ after decreasing $c>0$.
\bei
\item \emph{Kasner epochs.} Set $a_0(x)=\va(t_{2q},x)$ on the entrance ball, which contains all subsequent balls about $y$. Use $a_0(x)+(t-t_{2q})b_{0,q}$ and the corresponding lapse with the same future null velocity at every point. By~\autoref{prop:far-wall} the force on the entire ball is bounded by a polynomial in $S$ times $e^{-cS^{1/6}}$. The estimate in~\autoref{prop:rolling-Kasner-approx} holds for any such affine reference. The initial velocity error times the duration and the double time integral of the force therefore give $\eta\lesssim e^{-c'S^{1/6}}$. Choose the time-independent coframe of~\eqref{eq:kasner-adapted-coframe}. Each positive power of the integral of $\Xi_{\vS}e^{-\hsub/4}$ there satisfies the same bound after decreasing $c'$. Thus $\eta,\theta\leq1$ and the metric error in the reference orthonormal frame tends to zero as in~\autoref{def:Kasner-domain}.

\item \emph{Bounces.} At each point use the actual entrance data, freezing the active coefficient there. The single-wall equations of~\autoref{def:frozen-single-wall} allow the initial Hamiltonian defect. By~\eqref{eq:relative-wall-remainders} and~\autoref{prop:rolling-wall-coefficient}, the force remainder and $\del_t C_A$ are exponentially small. Since $|C_A|>c_0/2$ and $\mu$ is polynomially bounded, so is the prefactor in the bound for $\epsilon_A$ of~\autoref{prop:rolling-bounce-comparison}. Writing $\Delta t$ for the duration, the exponent and velocity errors are bounded respectively by $C(\Delta t)^2\sup\epsilon_A$ and $C\Delta t(1+\Delta t\sup\mu)\sup\epsilon_A$. Both are $\Obig(e^{-c'S^{1/6}})$.

On a gravitational bounce all symmetry walls are inactive. {For each $x$, restrict to the portion of the bounce on which $x\in\Mcal_t$, taking the closure at the last time of presence. Each reference gap $a_{\rm fro}^j-a_{\rm fro}^i$, $i<j$, is concave there by~\eqref{eq:gravitational-gap-concavity}. The minimum is attained at one of the two endpoints of this portion. Since the exponent error is less than one, the coframe construction of~\eqref{eq:kasner-adapted-coframe} applies with these endpoints.}

{\item \emph{The metric during a symmetry bounce.} We verify the comparison in an orthonormal frame. An estimate of the frame error in $g_{\ehat}$ alone would lose the exponential of the largest gap. Let $I$ be the bounce at wall $m$, and put $h_I=\sup_I\hsub$ and $d_I=\inf_{t\in I,\,x\in\Mcal_t}\fsub(\vatot(t,x))$. Then
\bse
\be
 h_I\lesssim S^{7/30},\qquad d_I\geq\fsub(c\sqrt S),\qquad h_I=o(d_I).
\ee
Indeed $\rho\asymp\sqrt{2+t}$ at the center, $\vatot\geq\rho$ there and the spatial oscillation tends to zero. The last comparison follows from~\eqref{eq:strong-ridge-position} for either thickness. The active height is at most $3h_I/4$, so each inactive height is at least $2d_I-3h_I/4$. Every term discarded in the equations for $\vb$ and $C_m$ contains an inactive bracket. Indeed, as in the proof of~\eqref{eq:inactive-first-shift}, every omitted shear weight contains an inactive symmetry wall and each torsion weight contains the gravitational wall. Differentiating a weight preserves its exponential factor. Integrating the equation for $C_m$ and applying the first estimate in~\autoref{prop:rolling-bounce-comparison} with these remainders give errors $\Obig(e^{-c d_I})$ in $C_m$ and the exponents. The same holds for $J_m=2C_m e^{-2w_m\cdot\va}$ since the actual height is nonnegative and the frozen height differs by less than one.

Write $F$ for the matrix of the true frame, $\del_tF=F A$ as in~\autoref{prop:rolling-Kasner-approx}. With $E$ the matrix unit in position $(m-1,m)$, set
\be
 V(t)=\mathrm{Id}+E\int_{\inf I}^t J_m(u)\,du,\qquad
 \widetilde F=FV^{-1},\qquad
 \del_t\widetilde F=\widetilde F\,V(A-J_m E)V^{-1}.
\ee
\ese
Here $E^2=0$. Define $V_{\rm fro}$ with $J_m^{\rm fro}$ in place of $J_m$. Both matrices and their inverses are polynomially bounded, and $V-V_{\rm fro}=\Obig(e^{-c d_I})$.

Replace the two active frozen exponents by their mean, leaving the others unchanged, and denote the resulting affine exponents by $\bar a^i$. This changes each exponent by $\Obig(1+h_I)$. In the matrix $V(A-J_m E)V^{-1}$ the active entry vanishes. Every remaining entry in position $(i,j)$, multiplied by $\exp(\bar a^j-\bar a^i)$, is $\Obig(e^{-c d_I})$. Indeed each contributing entry of $A$ has twice its gap in the negative exponential, and multiplication by $V^{\pm1}$ moves indices only within the active pair. Thus one inactive gap remains, up to $\Obig(1+h_I)$.

Integrating from the maxima of these affine gaps as in~\eqref{eq:kasner-adapted-coframe} gives a time-independent frame $\widetilde F M$ with $\exp(\bar a^j-\bar a^i)(M-\mathrm{Id})^i{}_j=\Obig(e^{-c d_I})$. The comparison frame $\widetilde F M V_{\rm fro}$ has matrix $V^{-1}M V_{\rm fro}$ in the true frame. Passing back to the frozen gaps costs at most a polynomial times $\exp(C h_I)$, including the contribution of $V_{\rm fro}-V$. Hence the orthonormal metric error is $\Obig(e^{-c' d_I})$ by the matrix calculation in~\autoref{prop:rolling-Kasner-approx}.

Finally diagonalize this comparison metric as in~\autoref{prop-Kasnergeom}, ordering the two axes by the incoming velocity. The affine velocity is $P_m\vb_{\rm in}-\mu_\diamond w_m/2$. It differs from $\vb_{\rm in}$ by $\Obig(e^{-cS^{1/6}})$ since $\mu_\diamond+u_{\rm in}=4(C_m^{\rm fro})^2 W_m(\inf I)/(\mu_\diamond-u_{\rm in})$ and the incoming speed has an inverse polynomial lower bound. By Step~{\bf 3} we may use the null velocity $b_{0,q}$ in this time-independent coframe, keeping the entrance exponents and adjusting the lapse accordingly. This adds only $\Obig(e^{-c'S^{1/6}})$ to the metric error over $I$, since the duration is polynomial and the two orthonormal frames of the unperturbed comparison metric differ by a spatial orthogonal matrix. The resulting generalized Kasner metric realizes the same pair of velocities up to the interchange of the two axes.}

\item \emph{Open covering.} The estimates hold also at the switching slices. There the closures of the observer balls lie strictly inside the larger balls. The models extend to a common spatial neighborhood of each such compact slice for a short time on both sides. Uniform continuity extends the comparison, with twice the error bound, to open domains relative to the development, including the initial slice. By~\autoref{def:billiard-decomposition} each completed bounce increases the active height from $\hsub(t_{\rm in})/3$ to $2\hsub(t_{\rm out})/3$, a difference at least $\hsub(t_0)/3$ by monotonicity. Bounded speeds on finite intervals exclude accumulation. Taking the extensions shorter than the adjacent intervals preserves local finiteness.
\eei
These domains cover the causal past of the observer in the common development, with accuracy tending to zero. Infinitely many of the bounces are gravitational by~\autoref{cor---inf-grav-boun}.
\end{proof}

{\paragraph{The comparison at a symmetry wall for $n=3$.}
For the logarithmic thickness one can check the separation of scales in Step~{\bf 4} without~\autoref{thm:cusp-closure}. Assume~\eqref{eq:passage-size-ridge} on the observed passage and $\rho^2\asymp2+t$ on the balls. Since $\rho\leq\vatot$, we have $2+t\lesssim D_q(1+\log D_q)^{3\beta}$ with $D_q=2+t_{2q}$. By~\eqref{eq:common-switching} and $\inf_I\vatot\gtrsim\sqrt{D_q}$,
\bel{eq:three-coframe-separation}
 \frac{h_I}{d_I}
 \lesssim \frac{D_q^{1/6}(1+\log D_q)^{\beta/2}}
                   {\sqrt{D_q}\,(1+\log D_q)^{-\beta}}
 = D_q^{-1/3}(1+\log D_q)^{3\beta/2}\longrightarrow0 .
\ee
Thus the exponential of any fixed multiple of $h_I$ is absorbed by the decay in $d_I$, also on an unfinished passage. This verifies the scale comparison in the coframe argument for~\autoref{thm:elephant-observers} below. The free and single-wall comparisons and the bounds on the unfolded velocity in that theorem are still required.\par}

{
\paragraph{The fraction of observers deep in the rolling regime.}
We keep the probability on observers fixed. On each bounded set of momenta the geodesic flow moves the phase points by a uniformly small amount when $L$ is large. Combined with conservation of volume, this gives the following local refinement.

\begin{corollary}[Fraction of timelike observers on a fixed interior ball]\label{cor:local-observer-fraction}
Use the geometry and rolling parameters of~\autoref{thm:local-rolling-law}. Fix $K$ and a probability $\mu$ on the initial cotangent bundle equivalent to Liouville volume. Let $\mu_K$ be its restriction to initial positions in $K$, normalized to mass one. For each sufficiently large $L$, let $\mathbb P_L$ be the law of the projected datum in Step~{\bf 3} of that theorem, including the initial restriction to the middle halves and averaging over the angular patches before evolution.

There are measurable sets of initial phases giving timelike observers with all the geometric conclusions of~\autoref{cor:geodesic-rolling-law}. Their $\mu_K$-fractions $F_L(q)$ satisfy
\bel{eq:deep-observers}
 \lim_{L\to\infty}\mathbb P_L\bigl(F_L>1-\epsilon\bigr)=1
 \qquad(0<\epsilon<1).
\ee
For each such $\epsilon$ and all sufficiently large $L$, the same event has positive probability under a single conditioned Gaussian seed law projected onto the constraints, as in~\autoref{thm:local-rolling-law}.
\end{corollary}
\begin{proof}
\noindent{\bf 1.} \emph{Selection before conditioning on any outcome.}
Let $\nu$ be normalized reference volume on $K$. By Steps~{\bf 3} and~{\bf 4} of~\autoref{thm:local-rolling-law}, the Borel set of surviving pairs has $(\mathbb P_L\otimes\nu)$-mass $1-o(1)$. By inner regularity choose a compact subset $\mathcal C_L$ losing at most $1/L$ in mass. For its fibers $E_q$, Fubini gives
\bel{eq:deep-centers}
 \mathbb E_{\mathbb P_L}\bigl[1-\nu(E_q)\bigr]=o(1).
\ee
For each positive integer $M$ use these fibers in~\eqref{eq:observer-limsup} and denote the resulting initial phases by $A_M(q)$. The compact image argument in Step~{\bf 1} of~\autoref{cor:geodesic-rolling-law} applies with momentum bound $M$ since each finite flow keeps $q$ fixed. The countable limit superior is jointly Borel. Put
\be
 F_L(q)=\mu_K\Bigl(\bigcup_{M=1}^{\infty} A_M(q)\Bigr).
\ee
This measurable fraction is independent of $\epsilon$. Every selected phase gives one geodesic for all future times by uniqueness on overlaps. The geometric comparison along its tube in~\autoref{cor:geodesic-rolling-law} applies to each finite $M$.

\vskip.2cm
\noindent{\bf 2.} \emph{Displacement in phase space.}
Fix $\epsilon$ and choose an integer $M$ so that $\mu_K(D_M(K))>1-\epsilon/2$. For the nonlinear solution the bounds for the frame and the first spatial derivatives in~\eqref{std-rolling-high} are polynomial with constants independent of $L$, by Steps~{\bf 2} and~{\bf 6} of~\autoref{thm:cusp-closure}. Hence the bound for $k_p$ in Step~{\bf 1} of~\autoref{cor:geodesic-rolling-law} is uniform in $L$. Since $2+t_0\asymp L^2$, the integrals of $\ell$ and $k_p$ from $t_0$ to infinity tend to zero by~\eqref{eq:common-switching}. For fixed $M$, backward integration of~\eqref{eq:observer-hamiltonian} and the momentum bound of~\autoref{prop:liouville-surviving-centers} give
\be
 \sup_{t_{\rm f}\geq t_0}\ \sup_{(y,p)\in D_M(E_q)}
 \bigl(|x(t_0)-y|+|p(t_0)-p|\bigr)
 \leq C_M\int_{t_0}^\infty(\ell+k_p)(u)\,du=:\eta_L\longrightarrow0 .
\ee
Indeed, integrating $|\dot p|\leq k_p(1+|p|)$ backwards gives $1+|p(t)|\leq (1+C M)\exp\bigl(\int_{t_0}^{\infty}k_p(u)\,du\bigr)$, independently of $t_{\rm f}$. Here $(y,p)$ is prescribed at $t_{\rm f}$, the differences are in a fixed coordinate chart and $E_q$ is the compact fiber in Step~{\bf 1}.

\vskip.2cm
\noindent{\bf 3.} \emph{The missing volume.}
The set $A(q)=A_M$ of~\eqref{eq:observer-limsup} for $E=E_q$ is jointly Borel by the same compactness argument. It lies in the closed $\eta_L$-neighborhood $D_M(K)^{\eta_L}$ and has Liouville volume $|B_1^n|M^n\vol_{g_{\ehat}}(E_q)$ by~\eqref{eq:observer-final-volume}. Writing $|\cdot|_{\rm Liouv}$ for this volume, we obtain on the event $\nu(E_q)>\alpha$
\be
 |D_M(K)\setminus A(q)|_{\rm Liouv}
 \leq (1-\alpha)|D_M(K)|_{\rm Liouv}
       +|D_M(K)^{\eta_L}\setminus D_M(K)|_{\rm Liouv}.
\ee
For fixed $M$, the volume tolerance supplied by absolute continuity of the fixed observer law is independent of the datum. The second term tends to zero by continuity from above for compact neighborhoods. By absolute continuity of $\mu_K$, we can first take $\alpha$ sufficiently close to one and then $L$ sufficiently large to make $\mu_K(D_M(K)\setminus A(q))<\epsilon/2$. Since $F_L(q)\geq\mu_K(A_M(q))$, we obtain for this fixed $\alpha<1$
\be
 \mathbb P_L(F_L\leq1-\epsilon)
 \leq\mathbb P_L(\nu(E_q)\leq\alpha)
 \leq\frac{\mathbb E_{\mathbb P_L}[1-\nu(E_q)]}{1-\alpha}
 \longrightarrow0 .
\ee
Finally the event in~\eqref{eq:deep-observers} has positive mass in at least one component for large $L$. Step~{\bf 4} of~\autoref{thm:local-rolling-law} transfers positivity by absolute continuity to a single conditioned and projected law. This last argument gives no uniform probability bound for that law.
\end{proof}
}

\section{Stability and selection of observers in spatial dimensions \texorpdfstring{$n\geq10$}{n at least 10}}\label{sec:high-dimensions}
\subsection{Outgoing Kasner directions and curvature growth}\label{sec:high-escape}

\paragraph{Strictly outgoing Kasner directions.}
We prove the nonoscillatory case of~\autoref{thm:BKL-fraction} on a spatial ball. For $n\geq10$ there are Kasner directions in which every dominant wall height increases at a strictly positive rate. We start inside the final Kasner epoch. In~\autoref{thm:high-stability} below we use the energy estimates of~\autoref{part:2} at a fixed Sobolev order, with a growth rate independent of that order. Interpolation then allows the decay of the wall brackets to control the evolution for all future billiard times. In~\autoref{cor:high-projected} below we select initial data and geodesic observers for both the Sobolev and Gevrey laws. There are no further bounces in this construction.

\Needspace{4\baselineskip}
\begin{lemma}[Existence of strictly outgoing Kasner directions]\label{lem:high-kasner-cap}
For every $n\geq10$ the Kasner sphere $\sum_i p_i=\sum_i p_i^2=1$ contains a nonempty relatively open set on which all the wall velocities $w_A\cdot p$ have a common strictly positive lower bound. For increasingly ordered exponents the velocities in~\autoref{def:billiard-chamber} are $1+p_1-p_{n-1}-p_n$ and $p_{i+1}-p_i$ for $1\leq i<n$.
\end{lemma}
\begin{proof}
We first take three equal exponents $p_-$ and $n-3$ equal exponents $p_+$, where
\be
 p_-=\frac{1-\sqrt{(n-1)(n-3)/3}}{n},\qquad
 p_+=\frac{1+\sqrt{3(n-1)/(n-3)}}{n}.
\ee
These exponents satisfy both Kasner identities. For this choice we have
\be
 n(1+p_--2p_+)=(n-1)-(n+3)\sqrt{\frac{n-1}{3(n-3)}} .
\ee
Positivity is equivalent to $3(n-1)(n-3)>(n+3)^2$, that is, $2n(n-9)>0$. The equalities between pairs of exponents cut out finitely many proper hyperplane sections of the sphere. We perturb the exponents on the sphere off these sections and order them increasingly. The gravitational inequality persists and the adjacent differences are now positive. Continuity gives a common lower bound in a sufficiently small neighborhood.
\end{proof}

\paragraph{Persistence of the outgoing direction.}
In the stability argument it suffices to keep the strict speed margin $w_A\cdot\vb\geq c>0$. Integrating $\del_t\va=\vb$ gives $w_A\cdot\va(t)\geq w_A\cdot\va(t_K)+c(t-t_K)$. Since $\hsub(t)=o(t)$, sufficiently large initial heights exclude any later entrance into a bounce.
\phantomsection\label{rates:use:22545}

\paragraph{Curvature blow-up and causal displacement.}
On a fixed Euclidean coordinate ball consider a vacuum solution in the billiard gauge for $u=t-t_K\geq0$. Suppose $w_A\cdot\va\geq h=H+cu$ and $w_A\cdot\vb\geq c$ for every wall, where $H,c>0$. Assume polynomial bounds in $u$ for $\va,\vb,\vS,P,P^{-1}$ and their fixed spatial derivatives through order two, with $P^i_j=\ehat^{*i}(\ve_j)$. Then causal curves have integrable coordinate speed and the Kretschmann scalar tends uniformly to infinity. We use no lower bound on any shear or torsion component.

Indeed $\va^n>0$ by the ordering and $w_1\cdot\va>0$. Also $\vatot-\va^n=w_1\cdot\va+\va^{n-1}-\va^1\geq(n-1)h$. By~\eqref{gK-expr} both the lapse $\vL=e^{-\vatot}$ and the coordinate speed are bounded by $C(1+u)^d e^{-(n-1)h}$ for some $C,d$. In the spatial orthonormal frame $E_i=e^{\va^i}\ve_i$ the coefficients of $\vL[E_i,E_j]$, $i\ne j$, contain a factor $e^{\va^i-\vatot}$, $e^{\va^j-\vatot}$ or $e^{\va^i+\va^j-\va^k-\vatot}$. For $k=i,j$ the last factor reduces to one of the first two. For distinct indices its exponent is at most $\va^{n-1}+\va^n-\va^1-\vatot\leq-h$. The scaled connection coefficients and their first fixed derivatives are therefore $O((1+u)^d e^{-h})$, increasing $d$ as necessary.

In this frame $\vL\vK$ has diagonal $\vb$ and exponentially small off-diagonal entries by the symmetry gaps. Since $\vL E_i=e^{\va^i-\vatot}\ve_i$ and $\vL E_i(\log\vL)$ decays, the curvature formula and the product rule give $\vL^2\mathrm{Rm}(g),\vL^2\nabla\vK=O((1+u)^d e^{-h})$ for the spatial tensors. Using only the vacuum Gauss--Codazzi calculation in the proof of~\autoref{prop--roll-curv} we obtain
\bel{eq:high-curvature}
 e^{-4\vatot}\operatorname{\mathbf{Kre}}(g^{(n+1)})=P_{\operatorname{\mathbf{Kre}}}(\vb)+O((1+u)^d e^{-h}).
\ee
At most one component of $\vb$ has absolute value less than $c/2$, by the adjacent gaps. Choosing two indices $i\ne j$ with $|\vb^i|,|\vb^j|\geq c/2$ in~\eqref{Kre-poly} gives $P_{\operatorname{\mathbf{Kre}}}(\vb)\geq 4(\vb^i\vb^j)^2\geq c^4/4$. Since $\vatot\geq(n-1)h$, the claim follows.

\subsection{Nonlinear stability on a final Kasner epoch}\label{sec:high-stability}
\paragraph{The frame and its inverse.}
Write $P^i_j=\ehat^{*i}(\ve_j)$. The frame equations are $\del_tP=PA$ and $\del_tP^{-1}=-AP^{-1}$, with strictly upper triangular entries $A_{ij}=e^{2(\va^i-\va^j)}\vS_i{}^j$ for $i<j$. Under the strict wall margin $w_A\cdot\va\geq H+cu$ and bounded first derivatives of $(\vb,\vS)$, one has $\|\ehat\va(u)\|_\infty\lesssim1+u$ and $\|A(u)\|_{W^{1,\infty}}\lesssim(1+u)e^{-2(H+cu)}$. The product rule and Gronwall's inequality bound $P,P^{-1}$ in $W^{1,\infty}$ and give convergence to inverse limits on every common ball. We establish the stronger bounds below.

\paragraph{Nonlinear stability near a Kasner solution.} We take $\ehat_i=\partial_i$ on a Euclidean coordinate ball $B_r$, fix $t_K$ and set $u=t-t_K$. Fix a Kasner vector $p$ as in~\autoref{lem:high-kasner-cap}, with $\min_A w_A\cdot p>2c>0$. Our reference solution is
\be
 a_*^i=2iH+p_i u,\qquad \vb_*=p,\qquad P_*=\Id,\qquad \vS_*=\vT_*=0,
\ee
where $P$ is the frame matrix introduced above. These spatially constant fields solve the vacuum equations by $\sum_i p_i=1$ and $G(p,p)=0$. We fix the velocity scale before increasing $H$. The key estimate below allows exponential growth in a high Sobolev norm with an exponent independent of its order. Interpolation then makes the cost of the two additional spatial derivatives smaller than the decay of the wall brackets.

\Needspace{10\baselineskip}
\begin{theorem}[Nonlinear stability in a strictly outgoing Kasner direction]\label{thm:high-stability}
Let $n\geq10$, $\ehat_i=\partial_i$ on $B_r$, and fix $t_K$ and a Kasner vector $p$ with $\min_A w_A\cdot p>2c>0$. Choose $H$ sufficiently large and then an integer $N$ sufficiently large. Suppose the data on a neighborhood of $\overline B_r$ satisfy the vacuum constraints and are at distance $\varepsilon$ from the preceding Kasner data in $H^{N+1}\times H^N$ on $B_r$. For $\varepsilon$ sufficiently small depending on $N,H$, one has the following conclusions, with $u=t-t_K$.
\bei
\item A vacuum Cauchy development exists in the billiard gauge on decreasing balls $B_{r(u)}$ with $r(0)=r$ and $r(u)>3r/4$ for all $u\geq0$. The pair $(g,\vK)$ is bounded in $H^{N+1}\times H^N$ on each finite time interval.
\item On these balls $w_A\cdot\vb\geq c$ and $w_A\cdot\va\geq H+cu$ for every wall. For some $\theta>0$ one has
\bel{eq:high-stable-low}
 \|(\vb-p,\vS,P-\Id,P^{-1}-\Id)\|_{C^2}
 +(1+u)^{-1}\|\va-a_*\|_{C^2}\leq C\varepsilon^\theta .
\ee
\item On $B_{r/2}$ the frame and its inverse converge to mutually inverse limits. In the orthonormal frame of the limiting generalized Kasner metric the error in the spacetime metric is $O_{N,H}(\varepsilon^\theta e^{-cu/2})$ in the sense of~\autoref{def:Kasner-domain}.
\eei
\end{theorem}

\begin{proof}
\noindent{\bf 1.} \emph{The bootstrap bounds and the domain.}
On a provisional interval we assume the left side of~\eqref{eq:high-stable-low} is at most $\delta$ on the evolving balls, where $\delta$ is small in terms of $n,p,c$ and will be decreased after choosing $N$. We use the local construction of~\autoref{sec:rolling-existence}, including Step~{\bf 3} of the proof of~\autoref{prop:two-restart} to propagate $H^{N+1}\times H^N$ regularity in transported coordinates. The initial norms in the bootstrap bound are $O_{N,H}(\varepsilon)$ by triangular decomposition and Sobolev embedding. At $u=0$ the reference symmetry gaps equal $2H$ and the gravitational height is $(n^2-3n+4)H$. Thus $w_A\cdot\va(0)\geq H$ and $w_A\cdot\vb\geq c$ by the bootstrap bound, giving $w_A\cdot\va\geq H+cu$ by integration. In this step we need only the velocity bound, without any prior estimate on the integral of the acceleration.

By~\eqref{gK-expr} and $\vatot-\va^n\geq(n-1)(H+cu)$, a common bound for the lapse and the coordinate speed of light, and our choice of radius, are
\be
 \ell(u)=C_n e^{-(n-1)(H+cu)},\qquad r(u)=r-2\int_0^u\ell(v)\,dv .
\ee
We choose $H$ large enough that $2\int_0^\infty\ell(v)\,dv<r/4$ and $H+cu>\hsub(t_K+u)$ for all $u\geq0$. The second choice is possible since $\hsub(t)=o(t)$ for either standard triple. It excludes even the first entrance of~\autoref{def:billiard-decomposition}. The lateral boundary contracts at twice the speed bound and thus has spacelike margin at least $\ell(u)$, uniformly positive on each finite interval. All spatial estimates below hold uniformly for radii in $[3r/4,r]$.

\vskip.2cm
\noindent{\bf 2.} \emph{A symmetric system with bounded coefficients.}
We transport the orthonormal Iwasawa frame at $t_K$ by $\mathcal D_t E_i=0$. In the notation of~\autoref{lem:transported-energy} we distinguish the connection variable $\mathsf H$ from the initial height parameter $H$, and the matrix $\mathsf P$ from the frame matrix $P$. With $\hache=\vL$ and repeated frame indices summed we have
\be
 \mathsf P_{ij}=\hache\vK(E_i,E_j),\qquad G_{ijk}=\hache g(\nabla_{E_i}E_j,E_k),\qquad
 X_i=\hache E_i,\qquad \mathsf H_j=G_{kjk}+X_j\log\hache .
\ee
As in~\eqref{eq:direct-array}, we include an inverse shear weight. We fix $\lambda>\max_i p_i-\min_i p_i$ independently of $N$ and put
\bse
\be
 v_{ij}=\exp(\va^j-\va^i-2(j-i)H-\lambda u),\qquad i<j.
\ee
We set
\be
 Z=({\mathsf P},G/\sqrt2,\mathsf H,x,O,P,P^{-1},(u_{ij},v_{ij})_{i<j}),\qquad
 X_i=x_i^l\partial_l,\qquad u_{ij}=e^{\va^i-\va^j}.
\ee
The orthogonal matrix $O$ is determined by $e^{\va^j}\ve_j=\sum_i O_{ij}E_i$. Thus $D=O^{\mathsf T}{\mathsf P}O$ has diagonal $\vb$ and $D_{ij}=u_{ij}\vS_i{}^j/2$ for $i<j$. We use the unweighted equations for these entries of~\eqref{eq:direct-array}. They read
\be
 \partial_t Z=\sum_{i,l}x_i^l B^i\partial_l Z+F(Z)
\ee
with a fixed polynomial $F$. On the space where $\mathsf P$ is symmetric and $G$ is skew in its last two indices, the constant matrices $B^i$ are symmetric and act only on the first three blocks, by~\eqref{eq:transported-energy}. Indeed $\partial_t x=({\mathsf P}-\Tr({\mathsf P})\Id)x$, $\partial_t O=O\Omega$ with $\Omega$ skew and $\Omega_{ij}=D_{ij}$ for $i<j$, and the strictly upper triangular matrix in $\partial_t P=PA$ has entries $2u_{ij}D_{ij}$. We also have $\partial_t P^{-1}=-AP^{-1}$, $\partial_t u_{ij}=(D_{ii}-D_{jj})u_{ij}$ and $\partial_t v_{ij}=(D_{jj}-D_{ii}-\lambda)v_{ij}$. Thus $F$ has no dependence on $N$ or $H$.

Let $Z_*$ denote the spatially constant reference fields. We claim
\be
 \|Z-Z_*\|_{C^1}\leq C\delta .
\ee
\ese
\bei
\item The spatial derivatives through order two of the differences of the exponents from the reference values are bounded by $\delta(1+u)$, including order zero. We apply the mean value formula along the segment of exponents, which preserves the wall margins. The decay in $u_{ij}$ and $e^{\va^i-\vatot}$ absorbs the polynomial factors. Taking $2\delta<(\lambda-\max_i p_i+\min_i p_i)/2$, the exponent of $v_{ij}$ on this segment is at most $2\delta-(\lambda-\max_i p_i+\min_i p_i)u/2$. Consequently all three differences of weights are $O(\delta)$ in $C^1$.
\item Since $\|\Omega\|_{C^2}\leq C\delta(1+u)^2e^{-H-cu}$ and $O(0)=\Id$, integration and the product rule give $\|O-\Id\|_{C^2}\leq C\delta$. This proves the claimed bounds for $\mathsf P=ODO^{\mathsf T}$ and $x=O\operatorname{diag}(e^{\va^j-\vatot})P^{\mathsf T}$.
\item The scaled connection in the Iwasawa frame is a linear combination of the scaled brackets in~\autoref{sec:high-escape}. These contain first derivatives of $P$ or $\va$ and hence are $O(\delta)$ in $C^1$. The change to the transported frame adds terms containing $x\partial O$, controlled by the preceding $C^2$ estimate. The same bound holds for $X_j\log\hache=-X_j\vatot$, which completes the estimate of $\mathsf H$.
\eei

\vskip.2cm
\noindent{\bf 3.} \emph{A growth rate independent of the Sobolev order.}
We take $N>n/2+3$ and write $V=Z-Z_*$ and $E_N^2=\sum_{|\alpha|\leq N}\|\partial^\alpha V\|_2^2$ with coordinate multi-indices. Initially $Z\in H^N$ since $O=\Id$ on the initial slice. At later times the geometric formulas alone give at least $H^{N-1}$ on compact intervals of existence, since the connection differentiates $O$. To justify the top order, use local Sobolev well-posedness for the displayed symmetric hyperbolic system with the same initial $Z$. The geometric fields have bounded first derivatives on finite intervals by Sobolev embedding. Uniqueness by the order-zero energy inequality identifies its $H^N$ solution with the geometric fields on the shrinking balls. Indeed the difference of the two principal coefficients multiplies a bounded first derivative, and the lateral flux has favorable sign. Local solutions may be constructed by extension across the current ball, with the strict speed margin retained in a collar. The $H^N$ estimate below then continues this identification up to every finite time in the bootstrap interval by the same local theorem, since the balls admit uniform Sobolev extensions. The extension preserves the linear tensor symmetries, and we may project the polynomial source onto that subspace since it already takes values there on the geometric solution.
Subtraction leaves no differentiated reference term. The lateral flux is nonpositive by Step~{\bf 1} and~\autoref{lem:transported-energy}. Indeed, for the outward normal $\nu$ and radius $r(u)$ the boundary matrix is $r'(u)\Id+\sum_{i,l}\nu_l x_i^l B^i$, nonpositive since $\big\|\sum_{i,l}\nu_l x_i^l B^i\big\|_{\rm op}\leq |x\nu|\leq\ell(u)$ and $r'(u)=-2\ell(u)$. Integration by parts costs $C\|\partial x\|_\infty E_N^2$. At order $N$ this is an integrated energy inequality. We first convolve the differentiated system in space on balls of radii $r(u)-h$, with kernel radius less than $h/2$. For fixed $h$ the commutator of convolution with $x_i^l\partial_l$ tends to zero in $L^2$ on compact time intervals. Indeed integration by parts in the kernel bounds its operator norm by $C\|\partial x\|_\infty$, and convergence follows by smooth approximation of the differentiated field in $L^2$. We then let $h\downarrow0$, discarding the boundary flux before either limit. The commutators in the square sum cost at most
\bse
\be
 C_N\bigl(\|\partial x\|_\infty E_N+
 \|x-x_*\|_{H^N}\|\partial V\|_\infty\bigr)\leq C_N\delta E_N .
\ee
Here and below the fixed-order product estimates follow by the Leibniz rule and Sobolev interpolation on balls of radii in $[3r/4,r]$. In each differentiated commutator of order $j\geq2$ we interpolate the two first derivatives between $L^\infty$ and $H^{j-1}$ with fractions $(k-1)/(j-1)$ and $(j-k)/(j-1)$ when $k$ derivatives hit $x$. For $j=1$ the estimate is immediate.

Let $C_0=\sup_{u\geq0,H\geq1}\|DF(Z_*(u))\|_{\rm op}$ in the Euclidean norm of the displayed blocks. This is finite since ${\mathsf P}_*=\operatorname{diag}p$, $G_*=\mathsf H_*=0$, $O_*=P_*=\Id$ and the reference weights and $x_*$ are bounded by one componentwise. Since $Z_*$ is spatially constant, we have
\be
 \sum_{|\alpha|\leq N}\langle\partial^\alpha V,\partial^\alpha(DF(Z_*)V)\rangle_{L^2}
 \leq C_0 E_N^2 .
\ee
Indeed the same matrix acts separately on every $\partial^\alpha V$, so summation introduces no factor depending on $N$. The Taylor remainder is a finite sum of products of at least two entries of $V$ with bounded spatially constant coefficients. Its $H^N$ norm is at most $C_N\|V\|_\infty E_N$ by the product estimate. Consequently
\be
 \frac12\partial_t E_N^2\leq(C_0+C_N\delta)E_N^2,\qquad
 E_N(u)\leq C_{N,H}\varepsilon e^{(C_0+1)u}
\ee
\ese
in the integrated sense, when $C_N\delta\leq1$. Initially $G,\mathsf H$ cost one derivative of the metric, and the remaining entries are smooth algebraic or exponential functions of the initial fields. The constants in the initial bound and the allowed size of the data need not be uniform in $N$. All constants from differentiating products multiply $\delta$ in the growth rate. We can therefore choose $N$ using $C_0+1$ before decreasing $\delta$.

\vskip.2cm
\noindent{\bf 4.} \emph{Recovering the unweighted shear.}
Since $D_*=\operatorname{diag}p$ and $D=O^{\mathsf T}{\mathsf P}O$, the product bound gives $\|D-D_*\|_{H^N}\leq C_N E_N$. Integration on nested balls gives the corresponding bound $C_{N,H}\varepsilon e^{(C_0+1)u}$ for $\va-a_*$. For $i<j$ the product $u_{ij}v_{ij}=e^{-2(j-i)H-\lambda u}$ is independent of space, so we have the exact identity
\bse
\be
 \vS_i{}^j=2e^{2(j-i)H+\lambda u}v_{ij}(D-D_*)_{ij}.
\ee
The exponential is spatially constant. The reference multiplier $v_{ij,*}$ has norm at most one on $H^N$. The product of $v_{ij}-v_{ij,*}$ with $(D-D_*)_{ij}$ costs at most $C_N\delta E_N$ since both factors are $O(\delta)$ in $L^\infty$ and $O(C_NE_N)$ in $H^N$. Hence
\be
 \|(\va-a_*,\vb-p,\vS,P-\Id,P^{-1}-\Id)\|_{H^N}
 \leq C_{N,H}\varepsilon e^{Bu},\qquad B=C_0+1+\lambda .
\ee
\ese
Thus $\lambda$ enters the growth exponent only once, regardless of the distribution of derivatives.

\vskip.2cm
\noindent{\bf 5.} \emph{Interpolation and improvement.}
Denote the tuple in the last display by $W$. Take $m=N-\lfloor n/2\rfloor-1>4$. Since $N-m>n/2$, the preceding bound controls $\|W\|_{C^m}$ by Sobolev embedding. The provisional bound gives $\|W\|_{C^2}\leq C\delta(1+u)$. Interpolating with $\theta=2/(m-2)$, so that $4=2(1-\theta)+m\theta$, we obtain
\bse
\be
 \|W\|_{C^4}\leq C_{N,r}\|W\|_{C^2}^{1-\theta}\|W\|_{C^m}^\theta\leq C_{N,H}\varepsilon^\theta(1+u)e^{\theta Bu}.
\ee
We now use the original equations~\eqref{Kasner-epoch-evol}. In particular
\bel{eq:high-forcing}
 \|\partial_t(\vb,\vS,P,P^{-1})\|_{C^2}
 \leq C e^{-2(H+cu)}\|W\|_{C^4}(1+\|W\|_{C^4})^d ,
\ee
\ese
where $d$ depends only on the finite list of monomials in~\autoref{thm:stable-equations}. To see this, express the torsion by the brackets of the columns of $P$ using $P^{-1}$. Each right-hand side contains a wall bracket, bounded by $e^{-2(H+cu)}$ by~\autoref{lem:subdom-brack}. Its derivatives retain the bracket. The remaining factors involve at most two spatial derivatives before commutation, including the derivative of the torsion. This accounts for the four derivatives needed after two further differentiations. For clarity, subtract the value of each term at the reference fields, whose total right-hand side vanishes. Interpolate linearly between the two sets of field values and spatial derivatives, treating $P$ and $P^{-1}$ as separate entries of the polynomial. Every intermediate exponent still satisfies the same linear wall margins. A derivative of a bracket along this segment retains the bracket and supplies a factor linear in $\va-a_*$. Differentiating any other factor supplies an entry of $W$ or one of its first four derivatives. The remaining factors are bounded by a polynomial in $1+\|W\|_{C^4}$ since the undifferentiated exponents occur only in the brackets. This proves~\eqref{eq:high-forcing}.

{The constants $c,\lambda,B,d$ are fixed before the choice of $N$. Since $\theta=2/(N-\lfloor n/2\rfloor-3)$, it suffices to take
$N>\lfloor n/2\rfloor+3+\max(2,2(d+1)B/c)$.
This gives both $m>4$ and $(d+1)\theta B<c$. Now choose $\delta$ as in Steps~{\bf 1}--{\bf 3}, in particular with $C_N\delta\leq1$, and finally take $\varepsilon$ sufficiently small.} The right-hand side of~\eqref{eq:high-forcing} is bounded by $C_{N,H}\varepsilon^\theta(1+u)^{d+1}e^{-cu}$. We integrate at fixed spatial points, then integrate $\partial_t(\va-a_*)=\vb-p$. The bracket formula also gives $\|\vT\|_{C^1}\leq C_{N,H}\varepsilon^\theta$. This proves~\eqref{eq:high-stable-low} with right-hand side strictly below $\delta/2$, uniformly in the endpoint of the bootstrap interval.

\vskip.2cm
\noindent{\bf 6.} \emph{Continuation.}
At a finite endpoint the bound~\eqref{eq:high-stable-low} controls $\va,\ehat\va,P,P^{-1},\ehat P,\vb,\vS$ uniformly on the prescribed balls. Both signs of each exponent are then bounded, so~\eqref{gK-expr} controls $g,g^{-1},\ehat g,\vK$ in $L^\infty$. The center is fixed and the Euclidean balls extend regularly across the endpoint, with radii bounded below by $3r/4$ and a positive lower bound for the spacelike margin by Step~{\bf 1}. The initial data have the required $H^{N+1}\times H^N$ regularity with $N>n/2+3$. Thus~\autoref{prop:two-restart} at Sobolev order $N$ and the local construction extend the solution. Continuity and Step~{\bf 5} preclude a first loss of the provisional bounds. To check the Cauchy property, let $y$ be any past-directed causal curve starting at time $u$. At each earlier time $v$ on the curve we have
\be
 r(v)-|y(v)|\geq r(u)-|y(u)|+\int_v^u\ell(w)\,dw>0 .
\ee
The speed bound gives a limit at any finite lower endpoint, and the margin keeps this limit in the interior. Thus every past-inextendible causal curve meets the initial slice exactly once. We now restrict to $B_{r/2}$ for the uniform comparison.

\vskip.2cm
\noindent{\bf 7.} \emph{Uniform Kasner approximation.}
By Step~{\bf 5} the tail integral of~\eqref{eq:high-forcing} is $O_{N,H}(\varepsilon^\theta e^{-cu/2})$, since $(1+u)^{d+1}e^{-cu/2}$ is bounded. Hence $\vb,P,P^{-1}$ converge in $C^2$ at this rate to $b_\infty,P_\infty,P_\infty^{-1}$. Integrating $\del_t\va=\vb$ once more gives the intercept $a_\infty$ and
\be
 \va(u)-a_\infty-u b_\infty=-\int_u^\infty(\vb(v)-b_\infty)\,dv .
\ee
The scaled spatial curvature and the off-diagonal entries of $\vL\vK$ decay by the calculation preceding~\eqref{eq:high-curvature}. Passing to the limit in the Hamiltonian constraint multiplied by $\vL^2$ gives $G(b_\infty,b_\infty)=0$. The total velocity stays positive by closeness to $p$. In~\autoref{def:generalized-Kasner} we use this velocity without normalizing its sum, set $a=a_\infty+u b_\infty$ and take the coframe dual to the columns of $P_\infty$.

The different exponential scales of the metric require the weighted coframe estimate in~\eqref{equa-theta-lambda}. At fixed $u$ the actual coframe in the limiting coframe has matrix $P(u)^{-1}P_\infty$. We use the frame equation $\del_t P=PA$ above. For $i<j$ the gap $\va^j-\va^i$ is at least $H+cu$ and grows at speed at least $c$. The difference of the actual and limiting affine gaps at $u$ is $O_{N,H}(\varepsilon^\theta e^{-cu/2})$. Using the factor $e^{-2(\va^j(v)-\va^i(v))}$ in $A_{ij}(v)$ we obtain
\be
 \int_u^\infty e^{a^j(u)-a^i(u)} |A_{ij}(v)|\,dv
 \leq C_{N,H}\varepsilon^\theta e^{-H-cu}\int_u^\infty e^{-2c(v-u)}\,dv .
\ee
For $J=\operatorname{diag}(e^{a^i(u)})$, the matrix $Y(v)=J^{-1}P(u)^{-1}P(v)J$ satisfies $Y(u)=\Id$ and $\partial_vY=YJ^{-1}A(v)J$. The preceding integral bound and Gronwall's inequality give $\|Y(\infty)-\Id\|\leq C_{N,H}\varepsilon^\theta e^{-cu}$, as required in~\eqref{equa-theta-lambda}. The intercept estimate controls the ratio of the two lapses minus one by $C_{N,H}\varepsilon^\theta e^{-cu/2}$. With the same control of the spatial exponent errors, the algebraic comparison in~\autoref{prop:rolling-Kasner-approx} proves the claim.
\end{proof}

\subsection{Selection of initial data and geodesic observers}\label{sec:high-selection}
\paragraph{Selection from a stability neighborhood.}
The common ball in~\autoref{thm:high-stability} allows us to select observers directly from their initial positions and momenta. Continuity of the constraint projection fixing the reference vacuum pair sends a sufficiently small seed neighborhood into the stability neighborhood. Both laws used below assign positive mass to this seed neighborhood.

\paragraph{Projected Sobolev and Gevrey laws.}
We apply this selection to the strictly outgoing Kasner data, using a larger ball for the projection onto the constraint set.
\begin{corollary}[Vacuum data near a strictly outgoing Kasner solution]\label{cor:high-projected}
Let $n\geq10$ and choose $N$ sufficiently large as in~\autoref{thm:high-stability}. On a spatial ball one obtains the conclusions of~\autoref{thm:BKL-fraction} for a projected Sobolev law with data in $H^{N+1}\times H^N$ and for a projected Gevrey law of any order $1<s<2$, with the corresponding regularity of the developments. With positive probability, a positive fraction of observers reach a curvature singularity in finite proper time and have a nondegenerate limiting frame. The causal past of each selected worldline down to the initial slice lies in a single approximate generalized Kasner domain, with no further bounces.
\end{corollary}
\begin{proof}
\noindent{\bf 1.} \emph{A common Sobolev neighborhood.}
Take a closed Euclidean ball $D$ with nonempty boundary in a flat torus and $B_r\Subset\operatorname{int} D$ concentric. Fix the Kasner data of~\autoref{thm:high-stability} on $D$, choosing $H$ as in Step~{\bf 1} of its proof. These spatially constant data extend to the torus and satisfy the constraints by spatial constancy and the Kasner identities. Every vacuum pair sufficiently close in $H^{N+1}\times H^N$ on $B_r$ gives the same speed and lapse bound $\ell$ and the polynomial bounds of~\autoref{sec:high-escape}, by~\eqref{eq:high-stable-low}. Set $I=\int_0^\infty\ell(v)\,dv<r/8$. The wall heights stay above the switching thresholds, so there is no further bounce.

\vskip.2cm
\noindent{\bf 2.} \emph{The two laws.}
For both laws we project on $D$ by~\autoref{thm:compact-seed-projection} with $m=N+1$, then restrict to $\Mcal=B_r$. The projection is on the domain with boundary. The torus serves to define the Gaussian tensors. The projection fixes the reference pair and is continuous in $\mathcal X^{N+1}$, which controls the norm of Step~{\bf 1} by~\eqref{equa-troisespaces}. Add to the reference pair the restrictions of two independent centered Gaussian tensors on the torus.
\bei
\item For the Sobolev law we choose the covariance regularity parameter strictly larger than $N+1$. By~\autoref{prop:truncation-proba}, the seed lies in any prescribed $\mathcal X^{N+1}$ neighborhood of the reference pair with positive probability.

\item For the Gevrey law we take $0<\rho<R_{\mathrm{cov}}^{1/s}/2$. A sufficiently small ball for the two perturbations in $\Gcal_{s,\rho}(L_{\mathrm B})$ has positive probability by the same proposition and gives both Sobolev smallness and a uniform coordinate Gevrey bound by~\autoref{prop:projection-gevrey-metric} below. By~\autoref{prop:projection-Gevrey} the projected pair retains order $s$ on a neighborhood of $\overline B_r$ since the projection center is constant and $\overline B_r$ lies in the interior of $D$.
\eei
In either case we condition on a seed ball small enough for Step~{\bf 1}.

\vskip.2cm
\noindent{\bf 3.} \emph{Gevrey regularity of the development.}
For Gevrey data we apply~\autoref{prop:two-restart} on $B_{r(u)}$ up to any finite time. The spacelike margin is at least $\min\ell>0$ on that interval, and~\eqref{eq:high-stable-low} and~\eqref{gK-expr} bound $g,g^{-1},\ehat g,\vK$. Thus the spatial Gevrey radius stays positive on each finite interval, with a lower bound allowed to depend on its endpoint.

For the time derivatives we adjoin $\va$ to $Z$ in Step~{\bf 2} of~\autoref{thm:high-stability}. The resulting system is polynomial and first order, with at most one spatial derivative in each product. The spatial bounds extend to the transported frame by the linear equation $\partial_u O=O\Omega$ with $\Omega_{ij}=e^{\va^i-\va^j}\vS_i{}^j/2$ for $i<j$, using the product estimate and Gronwall's inequality at a smaller radius. The connection costs one further spatial derivative, absorbed by decreasing that radius once more.

At any point we divide each formal Taylor coefficient of total degree $j$ by $(j!)^{s-1}$. For a spatial multi-index $\alpha$ and time degree $k+1$ we have $j=|\alpha|+k+1$. The equation determines this coefficient from the terms of spatial degree $\alpha$ and time degree $k$ on the right, with the factor $1/(k+1)$ from time integration. Each input has time degree at most $k$. The input degrees $j_i$ sum to at most $j$, counting the spatial derivative on its factor before differentiation. Hence $\prod_i(j_i!)^{s-1}\leq(j!)^{s-1}$. The usual coefficient of the spatial derivative and the factor $1/(k+1)$ are the same in the majorizing equation.

 After subtracting the value at the point, we majorize the normalized spatial series coefficientwise by $w(z)$, where $z=\sum_i y_i$ in spatial increments $y_i$ and $w=C_1z+C_2w^2$, $w(0)=0$, for sufficiently large $C_1,C_2>0$. Indeed the normalized spatial coefficients grow at most exponentially and $[z^j]w\geq C_1^j C_2^{j-1}$ for $j\geq1$. The identity $w'=C_1+2C_2ww'$ bounds $w^kw'$ coefficientwise by $(2C_2)^{-k}w'$ and $w^k$ by $C_1^{-1}(2C_2)^{-k}w'$. Thus $w(z+c_{\rm maj}\tau)$, with time increment $\tau$ and $c_{\rm maj}$ sufficiently large, majorizes the normalized series by induction on the time degree, since its time derivative dominates the polynomial right-hand side with absolute coefficients. The constants are uniform on the finite interval. Convergence of this majorant gives mixed derivatives of order $j$ bounded by $C^{j+1}(j!)^s$ after restoring the weight and using $\alpha!\,k!\leq j!$ for $|\alpha|+k=j$, also for the metric by~\eqref{gK-expr}.

\vskip.2cm
\noindent{\bf 4.} \emph{Pointed domains and observers.}
Since $I<r/8$, the radius $r/2-3I$ is greater than $r/8$. Every geodesic starting at $|x(0)|<r/2-3I$ with momentum in a fixed nonempty bounded open ball stays in a compact subball of $B_{r/2}$ by the speed bound. On every finite time interval the spatial derivatives of the Hamiltonian~\eqref{eq:observer-hamiltonian} are bounded by $C_{t_{\rm f}}(1+|\pi|)$ by regularity and positive definiteness of the metric. Gronwall's inequality excludes a finite endpoint. The proper time is bounded by the integral of the lapse and the Kretschmann scalar diverges by~\eqref{eq:high-curvature}. These initial conditions have positive Liouville volume and hence positive measure for any observer probability equivalent to it. For each such geodesic with spatial projection $x(u)$ we set $r_x(u)=3\int_u^\infty\ell(v)\,dv$ and obtain
\be
 |x(u)|+r_x(u)\leq |x(0)|+3I-2\int_0^u\ell(v)\,dv<r/2 .
\ee
The balls of radius $r_x(u)$ centered at $x(u)$ form a pointed domain with spacelike lateral boundary since $-r_x'=3\ell$ and the center moves at speed at most $\ell$. The inward speed of the boundary exceeds the causal speed bound by at least $\ell$. A past causal curve from $x(u)$ is at distance at most $2\int_v^u\ell(w)\,dw$ from $x(v)$ at time $v\leq u$. Thus the entire causal past lies inside this domain, where Step~{\bf 7} of~\autoref{thm:high-stability} gives the Kasner approximation. The pointed developments agree on overlaps as restrictions of the common Cauchy development in Step~{\bf 6}. Step~{\bf 7} of~\autoref{thm:high-stability} also gives the uniform limit of $P$ on $B_{r/2}$, as in the outgoing case of~\autoref{prop:asymptotic-generalized-Kasner}. In fact~\eqref{eq:high-stable-low} and $w_A\cdot\va\geq H+cu$ give $\|A\|_\infty\lesssim e^{-2(H+cu)}$ in the frame equation~\eqref{eq:rolling-frame-columns}. Both $P$ and $P^{-1}$ therefore have continuous, mutually inverse limits on this ball. Since $|\dot x|\leq\ell\in L^1$ and the limiting position lies in $B_{r/2}$, the two matrices along $x(u)$ converge to those limits at $x(+\infty)$. This uses only the Sobolev estimates for either law. This proves the nonoscillatory case of~\autoref{thm:BKL-fraction} with zero future bounces.
\end{proof}

\part{Hausdorff-maximal infinite oscillations in spatial dimension three}\label{part:4}
\Needspace{10\baselineskip}
\section{Angular estimates, cusp excursions and the transfer of shear and torsion}\label{sec:entrance-measure}
\subsection{Angular estimates for small exits in dimension 3}
A first small exit through walls $2,3,2$ restricts the possible values of a scalar function $F$ at the first entrance. We give two estimates for the probability of such an exit. Both use the same initial law throughout. The first compares two angles at one initial product. The second compares the angular sets shared by three initial products. Neither argument uses independence of successive reflections.

\paragraph{Elimination of the common frame coefficient.}
Let $u$ denote the initial corrected product, $y$ an angular coordinate and $\beta$ the remaining parameters. The measurable function $F$ is defined only for reached parameters.
Let $a,j,c$ be successive visits to walls $2,3,2$, with entrance times $l_a,l_j,l_c$. Write $S=\vS_1{}^2$, $T=\vT^1{}_{23}$, $P=ST/2$ and $E=\ve_3$. The corrected product and the trace at the first entrance are
\bse
\bel{eq:clean-c}
 \mathcal C=P-E(2\vbtot+\vb^1)+(J/M)(\vbtot+\vb^1),
\ee
\bel{eq:clean-trace}
 F(u,y)=\mathcal C(l_a)+V E_a\log|S(l_a)|,\qquad
 V=(\vb^1-\vb^3)(l_a).
\ee
\ese
Here $E_a$ acts at fixed time before evaluation at $l_a$. The initial ratio $J/M$ is constant along each history, but can change with the data. We take $u=\mathcal C(t_0)$.
For a dyadic group $N$, write $D$ for the parameters reaching the last entrance before the exit test and $B\subset D$ for the first small exits remaining after the two dilations. Set $h_N=N^{-8/3}$. The following calculation uses bounded $u,y$ intervals, $y>0$, and the two estimates
\bse
\bel{join:BG:base32}
 d\mu_b\le C_L\,d\beta\,du\,dy,\qquad \int d\beta\le C_L N,
\ee
\bel{join:BG:flat34}
 |F(u,y)+y s_0(u)|\le C_0h_N\qquad ((u,y)\in B).
\ee
\ese
All quantities may depend on the base. The same coefficient $s_0(u)$ must serve for all angles in a given fiber of $B$. In particular the second estimate requires comparison of the frames, in addition to the transfer of the product. It is not a consequence of a lower bound for $|ST|$.

\paragraph{Concentration of the entrance traces at zero.}\label{join:BG:multi34}
For $0<y<y_0$ let $D^y=\{u:(u,y)\in D\}$, and likewise for $B$. On $D^y\cap D^{y_0}$ define
\bel{BG:scalar34}
 H(u;y,y_0)=F(u,y)-(y/y_0)F(u,y_0).
\ee
The trace $F=W_a+u$ already includes the initial product. The explicit $u$ in this representation gives no independent lower bound on the derivative of $H$.

\begin{proposition}[Concentration of the entrance traces at zero]\label{prop:clean-zero}
Under~\eqref{join:BG:base32}--\eqref{join:BG:flat34}, let $m$ be the length of the set in $D^y\cap D^{y_0}$ where $|H|\le 2C_0h_N$. Then
\bel{BG:max34}
 \mu_b(B)\le C_L N\Bigl(N^{-1}\int\!\!\iint_{0<y<y_0}m\,dy\,dy_0\,d\beta\Bigr)^{1/2}.
\ee
\end{proposition}
\begin{proof}
On $B^y\cap B^{y_0}$ the terms involving $s_0$ cancel. Thus $|B^y\cap B^{y_0}|\le m$. At fixed base, the integral of the square of the angular fiber length in $du$ is twice the integral of this intersection length over $y<y_0$. Apply Cauchy--Schwarz in $u$ and then in the base variables, using~\eqref{join:BG:base32}.
\end{proof}

\paragraph{The contribution of gaps between reached parameters.}
Let $w=2C_0h_N$ and $d=1-y/y_0$. On a compact subset $K$ of the common reached parameters where the trace $H$ is Lipschitz, put $Z_w=\max(-w,\min(w,H))$. For each complementary interval $(p,q)$ inside the convex hull of $K$ use only the two endpoint values. For either sign $\sigma=\pm1$,
\bel{eq:joined-gap}
\begin{aligned}
 d\,|K\cap\{|H|\le w\}|
 &\le 2w+\int_{K\cap\{|H|\le w\}}(d-\sigma H')_+\,du\\
 &\quad+\sum_{(p,q)}\bigl(\sigma Z_w(p)-\sigma Z_w(q)\bigr)_+ .
\end{aligned}
\ee
To prove this, interpolate $H$ affinely on the gaps and then truncate at $\pm w$. The extension is Lipschitz. Its truncated derivative on $K$ equals $\mathbf1_{\{|H|\le w\}}H'$ almost everywhere, since the derivative vanishes almost everywhere on each level set. Subtract the integrals on the gaps from the total increment of $\sigma Z_w$ and use the fundamental theorem of calculus. This proves~\eqref{eq:joined-gap}, including countably many gaps. The interpolation is scalar and does not continue any Einstein development. To use the estimate for the whole fiber one must exhaust it up to null sets by such compact sets with control of both error terms. In particular, even a favorable slope on every reached interval need not control returns across gaps.

\paragraph{Separated returns.}
Put $d=1-y/y_0$. On a base and angle pair for which at most $k$ points of $\{u\in D^y\cap D^{y_0}:|H|\le 2C_0h_N\}$ can be separated by $h_N/d$, a maximal separated subset gives $m\le 2kh_N/d$. If $A_k$ is the exceptional mass in $N^{-1}d\beta\,dy\,dy_0$, the bounded length of the initial interval and integration in $y/y_0$ give, for $1\le k\le h_N^{-1}$,
\bel{BG:pack34}
 \mu_b(B)\le C_L N\bigl(A_k+kh_N(1+|\log(kh_N)|)\bigr)^{1/2}.
\ee
With $k=N^{1/3}$ the second term costs $O_L(N^{-1/6}\sqrt{1+\log N})$ in probability. This is summable over dyadic groups. It remains to control the exceptional mass, for instance by $O_L(N^{-2-\eta})$ with $\eta>0$.

\paragraph{Second moment of the angular length shared by three histories.}
Take three initial values $u_0,u_1,u_2$ on the same base. At $y_0$ let $L_0$ be the length of the set of $y<y_0$ where all three parameters reach both entrances and
\bel{BG:anchor34}
 |H(u_i;y,y_0)-H(u_0;y,y_0)|\le 4C_0h_N,\qquad i=1,2.
\ee
Set this length to zero if any reference entrance is missing. Restriction to the trace at the first entrance enlarges the test set compared with imposing every earlier cut.
\begin{proposition}[Second moment of the common angular length]\label{BG:nineprop34}
Under~\eqref{join:BG:base32}--\eqref{join:BG:flat34},
\bel{BG:second34}
 \mu_b(B)\le C_L N\mathcal J_N^{1/9},\qquad
 \mathcal J_N=N^{-1}\int L_0^2\,du_0\,du_1\,du_2\,dy_0\,d\beta .
\ee
\end{proposition}
\begin{proof}
Let $I$ be the intersection of the three angular fibers of $B$. For $y_0\in I$, $L_0\ge |I\cap(0,y_0)|$ by~\eqref{join:BG:flat34}. Integration in $y_0$ gives at least $|I|^3/3$ for the integral of $L_0^2$. If the section of $B$ has area $m_B$, the integral of $|I|$ over the three initial values equals $\int |B^y|^3dy\gtrsim_L m_B^3$. Another application of Hölder gives $\int |I|^3du_0du_1du_2\gtrsim_L m_B^9$. Integrate in the base and use~\eqref{join:BG:base32}.
\end{proof}

\paragraph{The angular slope for the return through walls 2, 3 and 2.}
The two quadratic expressions associated with the entrance and the exit determine the sign of the angular slope. We record the calculation separately, since it only involves the two directions of the billiard.

\begin{lemma}[Angular separation of small exits]\label{lem:angular-separation-232}
Fix $x\geq 1/2$. For $x+t>0$ put
\bel{eq:angular-polys-simple}
 F_a(t)=2t^2-t+2,\qquad F_+(t)=3t^2-3t+2,\qquad
 y=\frac{F_+'(t)}2-\frac{F_+(t)}{x+t}.
\ee
Then
\bel{eq:angular-simple}
 \frac{F_a'(t)-F_+'(t)}2-\frac{F_a(t)-F_+(t)}{x+t}
 =\frac{3x^2-4x-4}{2(3x^2+3x+2)}-\frac{x(x+2)}{3x^2+3x+2}\,y .
\ee
Suppose that on a subset of a fiber at fixed $\beta,u$ a nondecreasing function of $y$ differs from this expression by at most $C_L h_N$. The subset has diameter $O_L(h_N)$. Under~\eqref{join:BG:base32}, a measurable union of one such subset per fiber has mass $O_L(N^{-5/3})$.
\end{lemma}
\begin{proof}
Since $F_a-F_+=-t^2+2t$, the left-hand side is $(x-(x+1)t)/(x+t)$. Multiplying by $x+t$ and substituting $(x+t)y=3xt+3t/2-3x/2-2$ gives~\eqref{eq:angular-simple}. For $x\geq1/2$ one has $4x(x+2)\geq3x^2+3x+2$. Subtraction at any two reached angles bounds their distance by $8C_Lh_N$. Integration in $u,\beta$ costs at most $O_L(N)$.
\end{proof}
This conclusion concerns a single subset in each fiber. It gives no estimate for a union of arbitrarily many such pieces.

\subsection{Excursions in the cusp and the probability of a first ridge contact}\label{sec:three-cusp-geometry}
Walls $1$ and $2$ meet at infinity. Near their common endpoint the sum of their heights has bounded logarithmic derivative along every trajectory of bounded hyperbolic speed. This gives a bound for the probability of a first contact from the distribution of positions on the band alone. We distinguish this estimate from the description of individual geodesic rays by continued fractions.

\paragraph{The triangle in the upper half-plane.}
We describe how a deep excursion constrains the direction of a ray. Here $x$ is a coordinate in the upper half-plane, distinct from the spatial label $x_*$. On the hyperboloid we set
\be
\label{eq:triangle-upper-half}
 x\coloneqq\frac{p^1}{p^1+p^2},\qquad \eta\coloneqq\frac{1}{\sqrt2\,(p^1+p^2)},\qquad
 \zeta\coloneqq x+i\eta .
\ee
Substituting $p^3=\eta/\sqrt2-x(1-x)/(\sqrt2\,\eta)$ in $G$ gives the metric $(dx^2+d\eta^2)/\eta^2$. The inequalities $0\leq p^1\leq p^2\leq p^3$ become $0\leq x\leq1/2$ and $|\zeta|\geq1$. The reflections in walls $1,2,3$ act respectively by $-\bar\zeta$, $1-\bar\zeta$ and $1/\bar\zeta$. Their products include integer translations and inversion on the real axis. Thus the Euclidean algorithm sends every rational point to infinity. A ray with this rational endpoint becomes vertical after the transformation. At large height the two vertical sides suffice to fold it back into the chamber.

\paragraph{Deep excursions and rational approximations.}

For a finite irrational endpoint $\xi$ of the unfolded ray we have $|x-\xi|\lesssim\eta^2$ near $\xi$, since the ray is vertical or lies on a circle orthogonal to the real axis. A product of reflections acts by an integral fractional linear transformation of determinant $\pm1$, with conjugation for negative determinant. If it brings a point of the ray to height at least $H$ in the cusp, the coefficients $(q,-a)$ of its denominator, up to sign, satisfy for large $H$
\be
\label{eq:cusp-convergent}
 \frac{\eta}{|q\zeta-a|^2}\geq H,\qquad
 0<\eta\leq\frac1{Hq^2},\qquad
 \Bigl|\xi-\frac aq\Bigr|\lesssim\frac1{Hq^2}.
\ee
Indeed, the height of the unfolded forward ray is bounded, so $q\ne0$ for large $H$. We take $q>0$. The imaginary and real parts give $\eta\leq1/(Hq^2)$ and $|x-a/q|\leq\sqrt{\eta/H}/q$. As $H$ increases, such points must approach the forward endpoint, since the height has a positive minimum on each compact initial segment of the ray. Thus $|x-\xi|\lesssim\eta^2$ applies here. The constants here may depend on the ray. The fraction $a/q$ is reduced since the determinant is $\pm1$.

For sufficiently large $H$, irrationality implies $q\geq2$ and the estimate gives $|\xi-a/q|<1/(2q^2)$. We deduce that $a/q$ is a convergent of the continued fraction of $\xi$. To see this, we use the two finite expansions of the reduced fraction $a/q$, replacing the final entry $k\geq2$ by $k-1,1$ in the second expansion. For each expansion, appending a real tail $t>1$ gives $(at+a')/(qt+q')$, with $a'/q'$ the preceding convergent. The continued fraction recursion gives $aq'-a'q=\pm1$ with opposite signs for the two expansions and $0\leq q'\leq q$. The resulting intervals on either side of $a/q$ have lengths $1/(q(q+q'))\geq1/(2q^2)$, so one of them contains $\xi$. Thus deep excursions select particular rational approximations. The occupation argument below does not use a uniform approximation constant for these rays.

\paragraph{Time spent near the ideal vertex and the finite vertices.}
Near the common ideal endpoint of walls $1,2$ their sum is a null linear form. We can therefore estimate the relative change of their sum, saving the factor $1/h$ in~\eqref{eq:ridge-occupation}.

\begin{corollary}[First ridge contacts at the cusp in dimension 3]\label{cor:three-ridge}
Let $n=3$. For the stopped law~\eqref{eq:stopped-positions} use the square-root threshold, the same initial conditions ($m/h>3$ at the start), band~\eqref{eq:ridge-band}, and speed bound as in~\autoref{prop:ridge-occupation}. If $\mu_d$ on the band is dominated by $K_L\,dV_{\rm hyp}$ for almost every $d\geq cL$, then one has
\be
 \mathbb P(\sigma<\infty)\lesssim_c K_L L^{-1/3}.
\ee
\end{corollary}

\begin{proof}
\noindent{\bf 1.} \emph{The two heights at the cusp.}
Put $y=p^1+p^2$ and $x=p^1/y$. The chamber inequalities and the equation $G(p,p)=-1$ give
\be
 0\leq x\leq1/2,\qquad
 p^3=(2y)^{-1}-x(1-x)y,\qquad
 dV_{\rm hyp}\asymp dx\,dy .
\ee
Indeed the Jacobian of $(x,y)\mapsto(p^1,p^2)$ is $y$, and restriction to the unit hyperboloid divides the volume density by a constant times $y$. For $y$ small we have $m=y/2$ and $p_{\rm tot}\asymp1/y$. On the band $y\asymp(d\,y)^{-1/2}$, so $y\asymp d^{-1/3}$ and the area is $\Obig(d^{-1/3})$. Since the covector defining $y$ is null, the hyperbolic gradient of $y$ has norm $y$. Hence $|\partial_u\log y|\leq1$ for $u=\log d$. In the upper half-plane $p_{\rm tot}=(\eta^2+1-x+x^2)/(\sqrt{2}\,\eta)$, so $|\nabla_{\rm hyp}\log p_{\rm tot}|\leq1$ by direct differentiation. Thus $\partial_u\log(dp_{\rm tot})$ lies in $[0,2]$ almost everywhere. Since the logarithmic derivative of $\fsub$ with respect to its argument in logarithmic scale lies in $[0,1/2]$, we have $-1\leq\partial_u\log h\leq0$. Together with $|\partial_u\log y|\leq1$ this gives $|\partial_u(m/h)|\leq 6$ on this part of the band.

\vskip.2cm
\noindent{\bf 2.} \emph{Integration up to the first contact.}
Outside a fixed neighborhood of the ideal vertex the chamber is compact. For sufficiently large $d$, the band in this compact region lies near the two finite vertices. There, the two vanishing heights are independent coordinates, so the band has area $\Obig(d^{-1})$ and $1/h\lesssim\sqrt d$. On the last passage from $m/h=3$ to $m/h=2$ we bound the derivative of $m/h$ by a constant in the cusp and by a constant times $1/h$ on its complement. The passage need not be contained in either region. Indeed $m$ is Lipschitz on the compact part as the minimum of finitely many smooth functions. Integrating the absolute derivative along this passage costs at least one, even when the minimizing pair changes. We can therefore integrate the two bounds over all times spent in the band before contact. The terminal point has zero radial time measure. Tonelli's theorem and the assumed domination give
\be
 \mathbb P(\sigma<\infty)
 \lesssim K_L\int_{cL}^{\infty}(d^{-1/3}+d^{-1/2})\,\mathrm d(\log d)
 \lesssim_c K_L L^{-1/3}.\qedhere
\ee
\end{proof}

For the square-root threshold the conclusion tends to zero if $K_L=o(L^{1/3})$.

\begin{corollary}[First ridge contacts for logarithmic separation]\label{cor:three-log-cusp}
In the setting of~\autoref{cor:three-ridge}, use instead the logarithmic threshold of~\eqref{eq:rates-logarithmic} with $\beta>2$. With the same domination on the corresponding stopped band,
\bel{eq:three-log-cusp}
 \mathbb P(\sigma<\infty)\lesssim_{c,\beta,\ell_0} K_L(\log L)^{1-\beta/2}.
\ee
\end{corollary}
\begin{proof}
\noindent{\bf 1.} \emph{The width near the ideal vertex.}
Write $y=p^1+p^2$. The band condition and $p_{\rm tot}\asymp 1/y$ give
\be
 y\asymp d^{-1}+\frac{1}{y\,\Lambda(dp_{\rm tot})^\beta}.
\ee
In particular $y\gtrsim d^{-1}$, so $d\lesssim dp_{\rm tot}\lesssim d^2$ and $\Lambda(dp_{\rm tot})\asymp\log d$. Multiplication by $y$ gives $y^2\asymp(\log d)^{-\beta}$ since $y/d\lesssim d^{-1}$. The area in the cusp is therefore $O((\log d)^{-\beta/2})$.

\vskip.2cm
\noindent{\bf 2.} \emph{Occupation of the band.}
The bound $\ell_0>2\beta$ gives $0\leq z\fsub'(z)/\fsub(z)\leq1$. Thus $|\partial_u\log h|\leq1$ and the derivative of $m/h$ remains bounded in the cusp. On the compact part $h\asymp(\log d)^{-\beta}$, so the two finite vertices together cost $O((\log d)^{-\beta})$ after multiplication of the area by $1/h$. As in~\autoref{cor:three-ridge}, integration over the last crossing gives
\be
 \mathbb P(\sigma<\infty)\lesssim K_L\int_{\log(cL)}^\infty
 \bigl(u^{-\beta/2}+u^{-\beta}\bigr)\,du .
\ee
The first term gives~\eqref{eq:three-log-cusp}.
\end{proof}
In both corollaries domination on the stopped band is an input. An estimate for the ideal directions alone does not provide this bound for the positions in the Einstein evolution.

\subsection{Small exit probabilities from rational approximation of the entrance values}\label{sec:three-rational}
At one angle the outgoing product fixes a target interval about zero. At two angles one can eliminate a common frame coefficient as in Section~\ref{sec:entrance-measure}. We give the cost of each procedure in terms of degrees and exceptional lengths. The approximations need only hold at the parameters actually reached.

\paragraph{A single angle at the return through walls 2, 3 and 2.}
For the return $2,3,2$ we record a reduction which keeps the transverse frame coefficient. Use $N$ for the logarithmic scale, $h_N=N^{-8/3}$, $u=\mathcal C(t_0)$ for the initial corrected product and $y$ for the angular variable. Denote the other fixed parameters, including the transverse datum, by $\xi$ in this paragraph. Write $s_{\rm tr}$ for the transverse frame coefficient at the observed angle. At the first rank $a$ of the return put
\bel{eq:one-angle-zero}
 F_y(u)=\mathcal C(l_a)+V E_a\log|S(l_a)|,\qquad
 R_y(u)=F_y(u)+y s_{\rm tr}(u,y).
\ee
Here $E_a=\ve_3(l_a)$ and $V=(\vb^1-\vb^3)(l_a)$. We estimate the part of the small exits for which the return identity gives $|R_y|\le C_L h_N$ and the initial measure is dominated by $C_L\,d\kappa(\xi)\,dy\,du$ on bounded intervals, with $\int d\kappa\le C_LN$. These are the only inputs from the return calculation used in the following reduction. In particular no derivative of a projected datum is identified with a spatial derivative.

Here $S=\vS_1{}^2$ and $\mathcal C$ is the corrected initial product continued along the trajectory as in~\eqref{eq:clean-c} above. The coefficient $s_{\rm tr}$ may depend on the angle. At a fixed angle the entire sum $R_y$ must be approximated.

\paragraph{Length of the inverse image of a short interval.}
\begin{lemma}[Length of the small exit set at one angle]\label{lem:one-angle-zero}
At each fixed $(\xi,y)$, approximate $R_y$ on arbitrary subsets of the reached inputs by real rational functions $r_j$ within $C_L h_N$. Write $d_j$ for one plus the larger degree of numerator and denominator. For positive $\lambda,\sigma$, the length of the part of the small exit set covered at points where $|r_j'|\ge\lambda$ or $|r_j''|\ge\sigma$ is at most
\bel{eq:one-angle-length}
 C_L\sum_j d_j\bigl(h_N/\lambda+\sqrt{h_N/\sigma}\bigr).
\ee
The derivatives are those of the approximants. No derivative estimate on their errors is needed.
\end{lemma}
\begin{proof}
On the covered small exit set $|r_j|\lesssim_L h_N$ by the triangle inequality. For each fraction split at its poles and at the roots of $r_j'=\pm\lambda$ and $r_j''=\pm\sigma$, ignoring identities. Clearing denominators gives $O(d_j)$ intervals. Isolated endpoints have zero length. Where the first test holds, the derivative has constant sign and the mean value theorem bounds the diameter by $C_Lh_N/\lambda$. On each interval satisfying the second test take three points $u_1<u_2<u_3$ of the small set with consecutive gaps at least $b$. Their second divided difference has absolute value at most $C_Lh_N/b^2$ and equals $r_j''(v)/2$ for some intermediate $v$. Thus for $b$ sufficiently large compared with $\sqrt{h_N/\sigma}$ a maximal $b$-separated subset has at most two points. The intervals of radius $b$ about them cover the set. Only the rational function is evaluated between reached points.
\end{proof}

\paragraph{Integration over the initial parameters.}

With $N^{-1}d\kappa\,dy$ as averaging measure, denote by $\overline d$ the mean of $\sum d_j$ and by $\overline b$ the mean length of the reached inputs left uncovered or failing both tests. Measurable upper bounds suffice. Using the density bound and $Nh_N=N^{-5/3}$, $N\sqrt{h_N}=N^{-1/3}$ gives
\bel{eq:one-angle-cost}
 \mu_b(B)\lesssim_L N\overline b+
 \overline d\bigl(N^{-5/3}/\lambda+N^{-1/3}/\sqrt{\sigma}\bigr).
\ee
For comparison, take the two-angle function $F_y-(y/y_0)F_{y_0}$ for $0<y<y_0$. Applying the first derivative test to an arbitrary interval of width $O_L(h_N)$, using rational approximations to this difference within $C_L h_N$, with the exceptional length now counting all inputs without a valid first derivative test and the means taken in both angles, bounds the mean maximal preimage length by
\bel{eq:two-angle-cost}
 \overline M\lesssim_L\overline b+
                 N^{-8/3}\overline d/\lambda .
\ee
Indeed enlarging any target interval by the approximation error does not change the estimate. The two-angle test eliminates a common transverse coefficient. At one angle the coefficient stays in the function and the prescribed target avoids the square root from comparing two angular sections.
\phantomsection\label{rates:use:23392}

In particular these estimates do not require a continuation of the Einstein development between separated values of $u$. They also do not bound the degree cost or the exceptional length for the projected data. We return to this distinction after~\autoref{prop:restored-mark-loss} below.

\subsection{The corrected product of shear and torsion across reflections}\label{sec:three-exact-transfers}
The first two walls change different factors of the product $ST$. In both cases the derivative of the wall integral cancels against the velocity correction in~\eqref{eq:corrected-product-three}. At wall $3$ the correction changes because the frame moves. We first compute these changes up to an arbitrary observation, then specialize to completed reflections. The last subsection concerns compositions of the dominant transformations only.

\paragraph{The transfer up to the observation time.}
We work in dimension $3$ in the billiard gauge. Put $S=\vS_1{}^2=2C_2$, $T=\vT^1{}_{23}=2C_1$, $2C_3=\vS_2{}^3$ and $d=2\vbtot+\vb^1$.
Write $E=\ve_3$, $F=\ve_2$, $W=\vS_1{}^3$ and $H=\vT^1{}_{13}-\vT^2{}_{23}$. All fields on the right are evaluated at entry. Spatial differentiation precedes evaluation at the entrance and observation times.
For a passage at wall $A_i$, write $C$ for the active coefficient at entry ($C=C_{A_i}(l_i)$), $I=I_i(v)$ for the integral in~\eqref{eq:upper-primitive} and $\Delta_i$ for the change from $l_i$ to the observed time $v$. All spatial derivatives are taken at fixed times before evaluation. In the following calculation we retain just the active wall in~\eqref{Edom}, \eqref{Sdom} and~\eqref{Tdom}.

\begin{lemma}[Change of the corrected product on a partial passage]\label{lem:partial-product-three}
For the single-wall equations the changes are
\bel{eq:three-transfer-table}
\begin{array}{c|ccc}
 & A_i=1 & A_i=2 & A_i=3\\ \hline
 \Delta_i S&-E I-I(H+\vT_3)&0&-I W\\
 \Delta_i T&0&-E I+I H-I^2\vT^2{}_{13}&0\\
 \Delta_i W& F I+I(\vT^3{}_{23}+\vT^1{}_{12}+\vT_2)&0&0\\
 2\Delta_i C_3&0&I W&0\\
 \Delta_i F&0&I\ve_1&0\\
 \Delta_i E&0&0&I F
\end{array}
\ee
In particular, writing $Q=ST-2Ed$, one has
\bel{eq:partial-Q-three}
 \Delta_i Q=
 \begin{cases}
 2I\,E C-2C I(H+\vT_3),& A_i=1,\\
 2I\,E C+2C I(H-I\vT^2{}_{13}),& A_i=2,\\
 -I(WT+2Fd),& A_i=3 .
 \end{cases}
\ee
\end{lemma}
\begin{proof}
\noindent{\bf 1.} At wall $1$ the torsion and frame are constant. Integrating the two shear equations gives the first column. At wall $2$, $S,E,W,\vT^2{}_{13}$ are constant. The change of $F$ is $I\ve_1$. In the bracket with $E$ the components $\vT^1{}_{13}$ and $\vT^2{}_{23}$ change by $-I\vT^2{}_{13}$ and $I\vT^2{}_{13}$, respectively. Thus the integral of the evolving $H$ against the wall integral is $IH-I^2\vT^2{}_{13}$. Together with the spatial derivative $-EI$ this gives the change of $T$. The remaining shear equation gives $2\Delta_i C_3=IW$. At wall $3$, $F,W,T$ are constant and the changes of $S,E$ are $-IW,IF$.

\vskip.2cm
\noindent{\bf 2.} The velocity equation~\eqref{Adom-Bdom} gives $\Delta_i d=-CI$ at walls $1,2$ and $\Delta_i d=0$ at wall $3$. At the first two walls $E$ is fixed and the factor multiplying $-EI$ in $\Delta_i(ST)$ is $2C$. Hence
\be
 -2C EI-2E(\Delta_i d)=2I\,EC .
\ee
At the third wall $\Delta_i(Ed)=IFd$. Substitution gives~\eqref{eq:partial-Q-three} without using an exit time.
\end{proof}

\paragraph{Signed changes at a completed reflection.}
Let $u_i=w_{A_i}\cdot\vb(l_i)$. At a reflected exit the normal velocity changes from $u_i$ to $-u_i$ in the reflection model, so $I=-u_i/C$ when $C\ne0$. Put
\bel{eq:three-source-terms}
 \begin{aligned}
 \chi_i&=
 \begin{cases}
 E\log|C|-H-\vT_3,& A_i=1,\\
 E\log|C|+H+(u_i/C)\vT^2{}_{13},& A_i=2,\\
 -(WT/2+Fd)/C,& A_i=3,
 \end{cases}\\
 \widetilde\chi_i&=F\log|C|-\vT^3{}_{23}-\vT^1{}_{12}-\vT_2,\qquad A_i=1 .
 \end{aligned}
\ee
By~\eqref{eq:partial-Q-three} and the quotient rule for $FI$ we obtain
\bel{eq:three-cancellations}
 \Delta_i (ST)^{\rreg}=-2u_i\chi_i,\qquad
 \Delta_i W=-(Fu_i-u_i\widetilde\chi_i)/C\quad(A_i=1).
\ee
The first identity holds at all three walls. In particular differentiation of $(ST)^{\rreg}$ involves no separate term $\ehat(Eu_i)$.

For the actual evolution these identities are used with remainders. The observed transfer~\eqref{eq:upper-transfer} controls the field errors through one derivative. In $Ed$ the velocity defect must also be differentiated, so the differentiated formula at a free exit uses~\eqref{eq:second-free-defects}. We only use these bounds in their respective ranges. A direct passage with negligible final integral contributes no leading change in~\eqref{eq:partial-Q-three}. On an unfinished passage the observed integral must be retained.

\paragraph{Different sequences giving the same velocity reflection matrix.}
\begin{lemma}[Independence of the dominant transfer from the reflection sequence]\label{lem:three-word-independence}
For completed reflections with $I=-u_i/C_i$ and no remainders, the rational transformation of the frame, shear and torsion depends only on the total velocity reflection matrix. Two expressions agree wherever both are defined.
\end{lemma}
\begin{proof}
Here $i$ denotes the wall. Work in the polynomial ring of the formal coordinate derivatives of $\vb,\vS,\vT$ and the coordinate components of the frame, taking independent frame components and imposing only the skew symmetry of torsion in its lower indices. All generators have degree one, including undifferentiated components. Coordinate differentiation preserves homogeneity. Each calculation involves finitely many generators. Write $p_i=2C_i$, so that $(p_1,p_2,p_3)=(T,S,\vS_2{}^3)$. Denote the field update at wall $i$ with parameter $f$ by $\mathcal B_i(f)$, and the full substitution including reflection of $\vb$ by $s_i$, with $f=-2u_i/p_i$. Put
\bse
\be
 F=\ve_2,\quad E=\ve_3,\quad
 A=\vT^1{}_{13},\quad B=\vT^1{}_{12},\quad
 M=\vT^2{}_{12},\quad V=\vT^2{}_{13}.
\ee
By the transfer table~\eqref{eq:three-transfer-table} and the trace $\vT_j=\sum_k\vT^k{}_{kj}$, the nonzero shear increments are
\be
 \begin{aligned}
 \mathcal B_1(f)&:\quad \Delta S=-Ef-2Af,\quad \Delta W=Ff+2Bf,\\
 \mathcal B_2(f)&:\quad \Delta p_3=fW,\qquad
 \mathcal B_3(f):\quad \Delta S=-fW .
 \end{aligned}
\ee
\ese
At walls $2,3$ the frame changes by $F\mapsto F+f\ve_1$, $E\mapsto E+fF$, respectively. Torsion transforms by the corresponding change of basis in the bracket, including the derivatives of $f$, by~\eqref{Tdom}. This rule composes even for formal torsion. Indeed one expands $[aX,bY]=ab[X,Y]+a(Xb)Y-b(Ya)X$ with the prescribed bracket coefficients on the basis. Successive expansions agree by the product rule. At wall $1$ the frame and torsion are unchanged. Each $\mathcal B_i$ is additive in its parameter, $p_i$ is unchanged and $s_i$ is an involution commuting with coordinate differentiation.

Walls $1,3$ commute since $\mathcal B_3(g)$ sends $(E,A)$ to $(E+gF,A+gB)$. For commutation the extra term $-g(Ff+2Bf)$ in the wall $1$ change of $S$ is exactly the change caused by using the updated $W$ at wall $3$. For the sequence $2,3,2$ write $f,g,h$ for its successive parameters and $f',g',h'$ for those of $3,2,3$. Substituting $f=-2u_2/p_2$, $f'=-2u_3/p_3$ gives
\be
 g=\frac{-2(u_2+u_3)}{p_3+fW},\qquad
 g'=\frac{-2(u_2+u_3)}{p_2-f'W},\qquad
 f+h=g',\quad g=f'+h',\quad fg=g'h'.
\ee
{In the order $(\ve_1,F,E)$ the three entries above the diagonal of the frame change are $(f+h,fg,g)$ and $(g',g'h',f'+h')$, respectively, reading by rows. The increments of $(S,p_3)$ are $W(-g,f+h)$ and $W(-f'-h',g')$. Equality as rational functions implies equality of their coordinate derivatives and hence of the torsion changes.} These relations suffice for the triangle with angles $0,\pi/2,\pi/3$. Indeed two paths between chamber interiors differ by backtracking and circuits about finite vertices, by deforming one path to the other in the locally finite tiling. This proves independence of the representative of the total matrix $U$.
\end{proof}
This identity compares rational expressions. It does not continue a trajectory through a zero denominator or compare the accumulated remainders of different histories.

\subsection{The momentum constraint and total variation of the corrected product}\label{sec:three-total-variation}
The third momentum constraint gives a second expression for the corrected product at free times. To estimate its variation through a bounce we use the evolution equations. In particular, the absolute contribution of each of the first two walls can be computed from an incoming logarithmic derivative and the observed change of normal velocity. The resulting criterion in~\autoref{cor:three-absolute-increments} below keeps the weight of each passage.

\paragraph{The third momentum constraint at free times.}
\label{sec:three-evolution}
\label{subsec:deterministic-persistence}

We write $S=\vS_1{}^2=2C_2$, $T=\vT^1{}_{23}=2C_1$, $E=\ve_3$, $d=2\vbtot+\vb^1$ and $Q=(ST)^{\rreg}=ST-2Ed$ as in~\eqref{eq:corrected-product-three}. Each of the first two walls changes the coefficient of the other. The momentum constraint identifies the correction at free times. The cancellation of the derivatives of the heights follows from the evolution equations. For a spatial field $X$ fixed in time we set
\bse
\be
 \mathcal L(X)=2\Bigl(G(\vb,X\va)+X\sum_A p_A\Bigr).
\ee
Here $p_A=G(w^A,\vb)$ uses the dual vectors of~\autoref{lem:edge-basis}. In any dimension, with $\mathcal H=G(\vb,\vb)+2\Ucal_{\dom}$ and $\mathcal E=\del_t\vb-2\sum_A C_A^2e^{-2w_A\cdot\va}w_A$, the velocity equation~\eqref{Adom-Bdom} and duality give the exact identity
\be
 \del_t\mathcal L(X)=4\sum_A e^{-2w_A\cdot\va} C_A\,X C_A
 +2G(\mathcal E,X\va)+X\mathcal H+2XG\Bigl(\sum_A w^A,\mathcal E\Bigr).
\ee
Indeed $2G(\vb,X\vb)=X\mathcal H-2X\Ucal_{\dom}$, whereas $2X\sum_A\del_t p_A$ contributes $4X\Ucal_{\dom}$ and the last error. The derivative of the exponential in the resulting $2X\Ucal_{\dom}$ cancels the wall term in $2G(\del_t\vb,X\va)$. Thus the identity holds even at the turning point.

The dual vectors in dimension $3$ are $(1/2,1/2,1/2)$, $(0,1,1)$ and $(0,0,1)$. Thus $p_3=\vb^3-\vbtot$ and $p_1+p_2=-d$. In~\eqref{Jdom} with index $3$, the upper triangular shear has no entry in row $3$, and skew symmetry leaves only $(j,k)=(1,2)$ in the unweighted product. Consequently
\be
 0=2Ep_3+2G(\vb,E\va)
   +2\sum_{k=1,2}(\vb^3-\vb^k)\vT^k{}_{k3}-ST+\mathcal R_3 .
\ee
Subtracting $2Ed$ from the resulting expression for $ST$ gives
\be
 (ST)^{\rreg}=ST-2\ve_3(2\vbtot+\vb^1)
 =\mathcal L(\ve_3)+2\sum_{k=1,2}(\vb^3-\vb^k)\vT^k{}_{k3}+\mathcal R_3 .
\ee
\ese
Here $\mathcal R_3$ collects the weighted and subdominant terms, rapidly decreasing at free times under the polynomial bounds on the fields and their first derivatives. For the undifferentiated errors see~\eqref{eq:relative-wall-remainders}. For their derivatives we use the discarded terms in the differentiated equations, as specified below. We integrate $\mathcal L$ on the fixed fields $\ehat_l$ and evaluate the resulting linear form on $\ve_3$ at the observation time. This accounts for the change of frame.

For comparison, if $e^{\hstop}\lesssim(2+t)^\delta$ and $|\ehat C_A|\lesssim(2+t)^\gamma$ on the active passages, the first term of $\del_t\mathcal L$ costs at most $CD^{\gamma+\delta-1/3}$ on a dyadic interval of scale $D$, by the integrated force estimate below. Indeed we divide $C_A^2W_A$ by $C_A$ only once. For rapidly decreasing remaining terms this gives summability when $\gamma+\delta<1/3$. In contrast, differentiating the quotient $-u_i/C_i$ at each complete reflection produces $u_i XC_i/C_i^2$ and costs a second inverse coefficient.

\paragraph{Variation on an observed time interval.}
\paragraph{Assumptions on the trajectory and the wall integrals.}
For the corrected product and its increments we use the following common bounds up to the observation. Spatial derivatives are taken at fixed times on the common ball before evaluation at $x_*$. Constants are uniform in the endpoint for fixed initial data.
\bei
\item We assume separation with $\fsub(y)\gtrsim\sqrt y$, the wall alternatives~\eqref{eq:rolling-coefficients}, $e^{\hstop(t)}\lesssim\log t$, squeezing~\eqref{bound-NGVb-corr}, the radial bounds~\eqref{eq:ann-margin} and~\eqref{eq:ann-radial}, the count~\eqref{eq:weighted-entrances} and the hypotheses of~\autoref{prop:finite-passage}. These estimates use the lower bound for $C_A$ on its own passages. We justify any division by an inactive coefficient separately.
\item We assume polynomial bounds on the fields and their first derivatives, $|\ve_2\vb|\lesssim\qnum$ at free times and rapid decay through one spatial derivative for the errors of Step~1 of~\autoref{prop:impulse-gradient}, including the forces between bounces. Here rapid decay means a bound by every inverse power of the entrance time, or of $2+t$ on the free portions.
\item At the entrances $l_i$ we require the following bound on the shear, torsion and frame matrices $F$ of~\eqref{eq:upper-transfer} for fixed $\lambda\geq2$ and $1\leq\gamma_{\rm b}<3/2$
\bel{eq:coupled-entry-bounds}
 |F(l_i)|\leq C\bar q_i^{\gamma_{\rm b}},\qquad
 \bar q_i=\qnum(l_i)+\ell_i^\lambda(1+\log\ell_i),\qquad
 \ell_i=\log l_i.
\ee
\eei
The logarithmic term allows for short alternations. For any fixed $\lambda$ we still have $\bar q_i\lesssim(2+l_i)^{1/6}$ and $\bar q_i\lesssim(2+l_i)^{1/8}$ at wall $3$, since there $\vatot\lesssim\sqrt{2+l_i}$ in~\eqref{eq:weighted-entrances}. With logarithmic separation in~\eqref{eq:single-ridge-law} and the levels~\eqref{eq:common-switching},~\autoref{cor:logarithmic-bounce-count} gives $\qnum(l_i)^2\ell_i^2\lesssim \ell_i^{4+\beta}$. We may then take $\lambda=4+\beta$ and $\gamma_{\rm b}=1$ for the free bounds~\eqref{eq:three-zero-target}. With only the power count, the quadratic bound does not imply~\eqref{eq:coupled-entry-bounds}. The extra time power in~\eqref{eq:three-relaxed-free} also requires a separate check.

On each part $I$ of the trajectory with $D\leq 2+t\leq2D$ we have $\vatot\lesssim D^{2/3}$ by ridge separation. Since $Y\geq\rho^2\vbtot/(2\vatot)$, we get $\vbtot\lesssim D^{-1/3}$. Integrating the squeezing estimate gives
\bel{eq:three-wall-force}
 \int_I\Ucal_{\dom}\,dt\lesssim D^{-1/3},\qquad
 \sum_A\int_{I_A}|2C_AW_A|\,dt\lesssim (1+\log D)D^{-1/3},
\ee
where $W_A=e^{-2w_A\cdot\va}$ and $I_A$ is the part of $I$ spent at wall $A$. In the second estimate we used the lower bound on $|C_A|$ only on its own passages. For logarithmic thickness, the proof of~\eqref{eq:velocity-change-block} replaces $D^{-1/3}$ in both bounds by $D^{-1/2}(1+\log D)^{\beta/2}$. Thus the weighted scalar sum~\eqref{eq:velocity-change-tail} holds for $1<s<2$. The coarser bound~\eqref{eq:three-wall-force} alone gives summability for $1<s<3/2$, since $1-1/s<1/3$ is needed for a strict gain in that comparison.

\paragraph{Cancellation of the derivatives of the wall heights.}
Since $Q=ST-2Ed$, at any two times $l\leq t$ we have
\bse
\bel{eq:product-precision}
 |ST(t)|\leq\epsilon\quad\Longrightarrow\quad
 |Ed(t)+Q(l)/2|\leq\bigl(\epsilon+|Q(t)-Q(l)|\bigr)/2 .
\ee
Thus the accuracy of the fixed target $-Q(l)/2$ depends on the variation of $Q$. Even where $T$ stays away from zero, the quotient rule gives
\be
 Q/T=S-2E(d/T)-2d(ET)/T^2 .
\ee
\ese
Constancy of $T$ to leading order in time at wall $1$ gives no smallness of $ET$. This explains the derivative in the following estimate.
\begin{lemma}[Variation of the corrected product of shear and torsion]\label{lem:corrected-three-variation}
Keep the trajectory and error bounds stated above~\eqref{eq:coupled-entry-bounds} and allow an arbitrary upper bound $M_D\geq1$ for $|F(l_i)|+|\ve_2 d(l_i)|$ at the entrances reached with $2+l_i\leq 2D$. On every interval $I$ of the normal line with $D\leq2+t\leq2D$ one has
\be
 \int_I|\del_t (ST)^{\rreg}|\,dt
 \lesssim D^{-1/6}\Bigl(\int_I(W_1|\ve_3 T|^2+W_2|\ve_3 S|^2)\,dt\Bigr)^{1/2}
+D^{-1/3}M_D+(1+\log D)D^{-1/2}M_D^2.
\ee
\end{lemma}
\begin{proof}
\noindent{\bf 1.} \emph{Cancellation at the first two walls.}
Put $K=\vS_2{}^3$ and $H=\vT^1{}_{13}-\vT^2{}_{23}$ in this proof. From~\eqref{Adom-Bdom} we get $2\del_t(2\vbtot+\vb^1)=-W_1T^2-W_2 S^2$ up to discarded terms. Using the shear and torsion equations of~\autoref{subsec:equations-dominant} and differentiating the moving field by~\eqref{Edom}, we obtain
\be
\del_t Q={} W_1 T\,\ve_3 T+W_2 S\,\ve_3 S -W_1 T^2(H+\vT_3)+W_2 S^2 H +W_3 K\big(-2\ve_2 d-\vS_1{}^3 T\big)+\mathcal R ,
\ee
where $\mathcal R$ is rapidly decreasing. Cauchy--Schwarz and $\int_I\Ucal_{\dom}\,dt\lesssim D^{-1/3}$ give the first term of the estimate. The torsion factors in the next two terms are bounded by $CM_D$ at the corresponding entrances. At wall $1$ the torsion is fixed up to discarded terms. At wall $2$, $\del_t H=-2W_2 S\vT^2{}_{13}$ up to such terms, and $\vT^2{}_{13}$ varies only through the discarded terms. Summing~\eqref{eq:three-wall-force} over all dyadic blocks from the entrance bounds the accumulated rate by $O((1+\log l_i)l_i^{-1/3})$. This controls $H$ by $CM_D$ even if the entrance precedes the current block.

\vskip.2cm
\noindent{\bf 2.} \emph{The change of the frame.}
At wall $3$ the fields $\ve_2$, $2\vbtot+\vb^1$, $\vS_1{}^3$ and $T$ are fixed by the single-wall equations at wall $3$. Hence the parenthesis in the last line is $\Obig(M_D^2)$ by evaluation at entry. The dual edge at wall $3$ is null. The edge $w^3=(0,0,1)$ satisfies $-G(w^3,\va)=\va^1+\va^2\lesssim\rho$ since $0\leq\va^1\leq\va^2\leq\va^3$. Resolving both causal vectors along $\va/\rho$ and its orthogonal complement gives
\be
 0\leq -G(w^3,\vb)\leq 2Y\,\frac{-G(w^3,\va)}{\rho^2}\lesssim D^{-1/2}.
\ee
Since $\del_t G(w^3,\vb)=2C_3^2W_3$ up to rapidly decreasing errors, integration gives $\int_I W_3 C_3^2\,dt\lesssim D^{-1/2}$. On $I_3$ we divide once by $|C_3|$ and obtain $\int_{I_3}W_3|K|\,dt\lesssim (1+\log D)D^{-1/2}$. The endpoint bound holds at the observation itself.
\end{proof}

{For logarithmic thickness, the estimate with the active logarithmic derivative in~\eqref{eq:active-log-variation} below allows a larger range of growth exponents.}
The first term is summable over dyadic blocks if the integral under the square root is $\Obig(D^{1/3-\epsilon})$, $\epsilon>0$. One sufficient test is $|ET|\lesssim D^\nu$ on $I_1$ and $|ES|\lesssim D^\nu$ on $I_2$, with $\nu<1/3$. Indeed~\eqref{eq:three-wall-force} and the active lower bound give $\int_{I_A}W_A\,dt\lesssim D^{-1/3}(1+\log D)^2$. Off $I_A$ the large free height or separation from the active wall makes this contribution rapidly decreasing even after polynomial losses. The resulting bound is $D^{-1/6}(D^{2\nu-1/3}(1+\log D)^2)^{1/2}=D^{\nu-1/3}(1+\log D)$. The test concerns the active derivative, frozen at entry up to rapidly decreasing errors.

\paragraph{Summation of the algebraic errors.}
For these two errors, and hence for the remainder in~\eqref{eq:three-signed-increments} below, it suffices to have
\bel{eq:three-algebraic-series}
 \sum_{D\ {\rm dyadic}} (1+\log D)D^{-1/2}M_D^2<\infty .
\ee
Indeed Cauchy--Schwarz controls the linear error since $\sum_D D^{-1/6}/(1+\log D)<\infty$. The bound~\eqref{eq:coupled-entry-bounds} gives $M_D\lesssim D^{\gamma_{\rm b}/6}$, with $\gamma_{\rm b}<3/2$. More generally we may take $M_D\lesssim D^{1/4-\varepsilon}$, or even $M_D\lesssim D^{1/4}(1+\log D)^{-1-\varepsilon}$ for any fixed $\varepsilon>0$. Only the product $\vS_1{}^3 T$ at wall $3$ requires the quadratic bound. One may use the supremum of $|\ve_2 d|+|\vS_1{}^3 T|$ at the corresponding entrances in place of $M_D^2$.

\paragraph{The derivative needed on the active passages.}
We return to the variation of $Q=ST-2\ve_3(2\vbtot+\vb^1)$ in~\autoref{lem:corrected-three-variation}. With logarithmic ridge separation we can use the logarithmic derivative of the active coefficient directly. On $I_1$ the first term of $\del_t Q$ is $4W_1 C_1^2\ve_3\log|C_1|$, and on $I_2$ the second is $4W_2 C_2^2\ve_3\log|C_2|$. The corresponding inactive terms are rapidly decreasing by separation and the polynomial derivative bounds. Thus, in addition to~\eqref{eq:three-algebraic-series}, a sufficient condition for finite total variation of $Q$ is
\bel{eq:active-log-variation}
 \sum_{D\ {\rm dyadic}}
  \frac{(1+\log D)^{\beta/2}}{\sqrt D}\,
  \max_{A=1,2}\ \sup_{t\in I_A}
  \big|\ve_3(\log|C_A|)(t)\big|<\infty .
\ee
Here $I$ is the observed part of $D\leq 2+t<2D$ and an empty supremum is zero. Indeed $W_A C_A^2\leq\Ucal_{\dom}$, so the first bound of~\eqref{eq:three-wall-force} in its logarithmic form applies up to the observation, even inside a bounce. Growth of the displayed derivatives like $D^\nu$ with any $\nu<1/2$ suffices. This test controls the change of the product corrected by the velocity derivative. It gives no separate lower bound for either factor.

\paragraph{Signed increments and total variation at successive passages.}
\paragraph{Signed increments during complete and unfinished bounces.}
The correction $-2Ed$ removes the derivatives of the wall heights from the evolution of $ST$. On a complete reflection the remaining derivative of the active coefficient is multiplied by the integral of the wall force. This produces the logarithmic derivative of the coefficient with the signed incoming velocity as its weight. We exploit this cancellation by integrating the first two terms of $\del_t (ST)^{\rreg}$ before taking absolute values. Use $I_i$ from~\eqref{eq:accumulated-impulse}, $u_i(x)=w_{A_i}\cdot\vb(l_i,x)$ and $C_i(x)=C_{A_i}(l_i,x)$. In scalar estimates we evaluate at $x_*$ after differentiation at fixed times.

\Needspace{4\baselineskip}
\begin{proposition}[Signed increments of the corrected product]\label{prop:three-signed-increments}
Under the assumptions of~\autoref{lem:corrected-three-variation} and~\eqref{eq:three-algebraic-series}, at every free time $v$ one has
\bel{eq:three-signed-increments}
 (ST)^{\rreg}(v)=(ST)^{\rreg}(t_0)-2\!\!\!\sum_{\substack{r_i\leq v,\ A_i=1,2\\ \text{complete reflections}}}
 u_i\,\ve_3(l_i)\log|C_i|+\mathcal R(v),
 \qquad \sup_v|\mathcal R(v)|\lesssim 1 ,
\ee
where the increments of the remainder over the successive free epochs and complete passages are absolutely summable. During an unfinished passage at wall $1$ or $2$ one adds $2I_i(v)\,\ve_3(l_i)C_i$ to the right-hand side. At wall $3$ the same formula holds without this addition.
\end{proposition}

\begin{proof}
\noindent{\bf 1.} \emph{The derivative of the active coefficient.}
By the proof of~\autoref{lem:corrected-three-variation}, the terms other than $4W_AC_A\ve_3 C_A$ on passages at $A=1,2$ have summable integrals in absolute value, including the whole contribution at wall $3$. The partial identity~\eqref{eq:partial-Q-three} explains why no spatial derivative of the integral remains. At walls $1,2$ the field $\ve_3$ and the active coefficient evolve only through discarded terms by~\eqref{Edom}, \eqref{Sdom} and~\eqref{Tdom}. This holds for the first derivative of the coefficient as well. Since $4W_AC_A=2\del_t I_i$, freezing just the derivative at $l_i$ gives $2I_i(v)\,\ve_3(l_i)C_i$ up to a rapidly decreasing error. The polynomial duration bound~\eqref{eq:finite-passage} and the count~\eqref{eq:weighted-entrances} make these errors summable.

\vskip.2cm
\noindent{\bf 2.} \emph{The change in normal velocity.}
By~\eqref{eq:upper-primitive}, $2C_iI_i(v)$ equals the change in normal velocity up to a rapidly decreasing error. The tangential velocity is constant to this accuracy. The constraint and the small entrance potential therefore give $|w_{A_i}\cdot\vb(v)|^2\leq u_i^2$ up to such an error. At a free exit the two squares agree to the same accuracy. The outgoing normal velocity is $-u_i$ for a reflection and $u_i$ for a direct passage to this accuracy. Hence $C_i I_i(r_i)=(-u_i-u_i)/2=-u_i$ in the first case, while the direct passage contributes only a rapidly decreasing error. The inverse coefficient costs at most $\log l_i$ times a constant. Summation gives~\eqref{eq:three-signed-increments}, keeping the partial integral if there is no exit.
\end{proof}

{At an entrance $l_b$, divide~\eqref{eq:three-signed-increments} by $2$ and restore $\ve_3(2\vbtot+\vb^1)$ to recover $2H_b=(ST)(l_b)/2$ in~\eqref{eq:lamantin-two-terms} below. Only the preceding completed reflections enter the sum. During passage $b$ at wall $1$ or $2$ the additional term after division is $I_b(v)\ve_3(l_b)C_b$. Replacing $I_b(v)$ by its reflected value would require the exit.}

\begin{corollary}[Total variation in terms of the incoming logarithmic derivatives]\label{cor:three-absolute-increments}
Under the assumptions of~\autoref{prop:three-signed-increments}, let $v_i$ be the earlier of the observed time $v$ and the end of passage $i$, using $v$ if no exit has been reached. Write $E_i=\ve_3(l_i)$. Uniformly in $v$ for fixed initial data,
\bel{eq:three-observed-variation}
 \int_{t_0}^{v}|\del_t Q|\,dt
 =2\!\!\sum_{\substack{l_i\leq v\\A_i=1,2}}
       |I_i(v_i)|\,|E_i C_i|+O(1).
\ee
On an infinite development with successive completed passages, $Q$ has finite total variation if and only if
\bel{eq:three-absolute-criterion}
 \sum_{\substack{A_i=1,2\\ \text{complete reflections}}}
 |u_i|\,\bigl|E_i\log|C_i|\bigr|<\infty .
\ee
\end{corollary}
\begin{proof}
On the observed portion of a passage at wall $1$ or $2$ put $g(t)=2\del_t I_i(t)\,E_i C_i$ and put $g=0$ elsewhere. The proof of~\autoref{lem:corrected-three-variation} bounds the integral of the absolute algebraic errors by the summable costs in~\eqref{eq:three-algebraic-series} and the preceding linear estimate. Free portions and wall $3$ are included in this bound up to rapidly decreasing errors. On the other passages the cost of freezing the derivative is bounded by
\be
 2\sum_i\int_{l_i}^{v_i}|\del_t I_i|\,
 \bigl|\ve_3(t)C_{A_i}(t)-E_i C_i\bigr|\,dt ,
\ee
where the sum is restricted to the observed passages at walls $1,2$. This is bounded uniformly in $v$ by the rapid decay of the difference and~\eqref{eq:three-wall-force}. Hence $\int_{t_0}^v|\del_t Q-g|\,dt=O(1)$.

The active lower margin and continuity fix the sign of $C_{A_i}(t)$ on each such passage. Since $W_{A_i}>0$,~\eqref{eq:accumulated-impulse} gives $\int_{l_i}^{v_i}|\del_t I_i|\,dt=|I_i(v_i)|$. The reverse triangle inequality now proves~\eqref{eq:three-observed-variation}. At completed exits Step~{\bf 2} of~\autoref{prop:three-signed-increments} replaces $|I_i(r_i)|$ by $|u_i/C_i|$ for a reflection and by zero for a direct passage. The absolute errors remain summable after multiplication by the polynomially bounded $|E_i C_i|$. Taking increasing free times proves the equivalence.
\end{proof}
The criterion concerns absolute variation. Convergence of the signed sum alone would not give this conclusion. Even finite variation leaves open the distance of $Ed$ from $-Q/2$ in~\eqref{eq:product-precision}.

\section{Initial vacuum data and the persistence of individual wall coefficients}\label{sec:three-transfers}
\subsection{Initial vacuum data and a criterion for the persistence of wall 3}
We construct data with all three wall coefficients positive and with a nonzero transverse derivative of the velocity. The momentum constraint determines the initial shear at wall $2$. During the evolution the coefficient of wall $3$ changes principally at wall $2$. We estimate this change from the relative shear at the preceding exits from wall $1$. The estimate is conditional on~\eqref{eq:relative-wall-shear} below. Initial positivity alone does not imply this bound.

\paragraph{Initial vacuum data in dimension \texorpdfstring{$n=3$}{n = 3}.}
The bracket $[\ve_2,\ve_3]=\ve_1$ now couples the gravitational wall to the shear $\vS_1{}^2$ in the momentum constraint. We balance this term by varying the first two exponents in opposite directions, preserving the volume density. Varying the Kasner direction along the third coordinate also gives the transverse derivative needed in~\autoref{sec:initial-rolling-probability}.

\begin{proposition}[Initial rolling margins and a transverse velocity derivative]\label{prop:three-start}
Let $s>1$ and $n=3$. Take the square-root or logarithmic thickness in~\eqref{eq:single-ridge-law} with the switching level~\eqref{eq:common-switching}. On a fixed compact coordinate ball one can choose a Gevrey-$s$ frame $\ehat$ and $\lambda>0$ such that, for every sufficiently large $L$, there are Gevrey-$s$ vacuum data with $\ve=\ehat$ and future timelike velocity. Throughout the ball one has $\rho_0^2\asymp t_0=c_3^2L^2$, $\vbtot=\lambda/L$, $1/4<Y<3/4$ and $0<c\leq C_A\leq C$ for all three walls. The initial Kasner condition~\eqref{eq:initial-kasner-cut}, the rolling margins~\eqref{eq:rolling-strengthened} with $\vartheta=1/2$ and the rescaled bound~\eqref{eq:unscaled-start} hold with a common Gevrey radius and constants independent of $L$. The components of $\ve_3\vb$ sum to zero and its size is comparable to $L^{-1}$. More precisely, one has
\bel{eq:three-transverse-start}
 G(\ve_3\vb,\ve_3\vb)\asymp L^{-2},\qquad
 \max_{j,k}|G(\ehat_j\vb,\ehat_k\vb)|\lesssim L^{-2}.
\ee
\end{proposition}

{The scale $L^{-2}$ in~\eqref{eq:three-transverse-start} controls a spatial derivative. For the probability estimate we also vary the initial direction as a parameter of the data. In~\autoref{prop:lamantin-direction} below the squared spatial derivative can be reduced to order $B_L^{-2}$ while the angular and longitudinal parameters still give the uniform change of variables of~\autoref{prop:elephant-joint-law} below.}
\phantomsection\label{rates:use:20323}
\begin{proof}
\noindent{\bf 1.} \emph{Balancing the momentum constraint.}
We take $\ve=\ehat$ with $\ve_1=\del_1$, $\ve_2=\del_2$, $\ve_3=\del_3+x^2\del_1$ and put $u=x^3$. On a small compact interval about zero we choose a regular analytic arc $p(u)$ of the Kasner circle and a constant $\kappa$ such that $|p_1-p_2|,|\del_u p|\geq c_*>0$ and $\kappa(p_1-p_2)>0$. We take $\lambda=(2\sum_i i(1-p_i(0)))^{-1}$ to normalize $Y$ to leading order at the center. On a ball with $|\kappa u|<1/4$ we prescribe
\bse
\be
 \va=L(1+\kappa u,2-\kappa u,3),\qquad
 \vb^3=\lambda p_3/L,\qquad \vb^1+\vb^2=\lambda(1-p_3)/L .
\ee
Thus $\Delta=\vb^1-\vb^2$ determines the remaining components. For a fixed $s_2>0$ we set
\be
 \vS_1{}^2=2\kappa L\Delta+2\lambda\,\del_u p_3/L,\qquad
 \vS_2{}^3=s_2,\qquad \vS_1{}^3=0 .
\ee
\ese
In the momentum constraint~\eqref{Jscr-explicit} below, $\ve_1$ and $\ve_2$ annihilate all components, $\vS_2{}^3$ is constant and $\vS_1{}^3=0$. Since the only nonzero bracket up to antisymmetry is $[\ve_2,\ve_3]=\ve_1$, the only possible bracket contribution to the first two equations is proportional to $\vS_1{}^3=0$. The weighted divergences vanish since they differentiate in directions $1,2$. In the unweighted divergences the derivatives in direction $3$ act on the constants $0$ and $s_2$. Thus the third equation reduces to $2\kappa L\Delta-\vS_1{}^2+2\del_u\vb^3=0$. The volume density is $d=e^{-6L}$. Since $\vbtot=\lambda/L$, the mean curvature is constant and~\eqref{eq:joint-kasner-time} holds.

\vskip.2cm
\noindent{\bf 2.} \emph{The scalar constraint.}
Put $\Delta_0=\lambda(p_1-p_2)/L$. The Kasner relations give $G(\vb,\vb)=(\Delta^2-\Delta_0^2)/2$. In~\eqref{Hscr-explicit} below all torsion traces vanish. Only $\Rbb_3=2\kappa^2L^2$ contributes to the sum involving the derivatives of the exponents, giving $2\kappa^2L^2e^{-6L}$. Including both shears and the bracket and multiplying by $2$, we obtain
\be
 \Delta^2+e^{-2L(1-2\kappa u)}(\vS_1{}^2)^2
 =\Delta_0^2-e^{-4L(1+\kappa u)}-s_2^2e^{-2L(1+\kappa u)}-4\kappa^2L^2e^{-6L}.
\ee
Choose a fixed complex neighborhood with $|\kappa u|<1/4$ and $|\Delta_0|\geq c/L$. On $|\Delta-\Delta_0|\leq MLe^{-L}$, for each fixed $M$ and large enough $L$, we have $|\Delta+\Delta_0|\geq c/L$ and $|\vS_1{}^2|\leq C$ with $C$ independent of $M$, since $ML^2e^{-L}\leq1$. On the boundary $|\Delta^2-\Delta_0^2|\geq cMe^{-L}$ while the sum of the moduli of the other terms is at most $C'e^{-L}$ with $C'$ independent of $M$. We choose $cM>C'$ and then $L$ large. Only $\Delta_0$ lies in the disk among the roots of $\Delta^2-\Delta_0^2$. Rouch\'e's theorem gives one simple root of the full equation. The local holomorphic roots given by the implicit function theorem agree by uniqueness in the disk. Conjugation gives a real root on the real slice, where $\Delta^2-\Delta_0^2<0$ and $\vbtot>0$.

\vskip.2cm
\noindent{\bf 3.} \emph{Margins and transversality on the ball.}
Cauchy's estimate on a smaller fixed neighborhood gives $\Delta-\Delta_0=\Obig(Le^{-L})$ also after one derivative. Consequently $\vS_1{}^2=2\kappa\lambda(p_1-p_2)+o(1)$ is uniformly positive. The wall coefficients are $1/2,\vS_1{}^2/2,s_2/2$, and the corresponding heights are $2L(1+\kappa u),L(1-2\kappa u),L(1+\kappa u)$. Each height is bounded below by a positive multiple of $L$. We have $\rho_0^2\asymp L^2$, with $\rho_0^2=t_0$ at the center, and $Y=1/2+\Obig(|u|)+\Obig(L^2e^{-L})$. We shrink the ball once to obtain~\eqref{eq:balanced-scales}. At $\vatot=6L$ we have $\fsub(6L)=o(L)$ in both cases. For the square-root thickness the compression rate at $t_0$ is of order $L^{2/3}$. For the logarithmic thickness, inversion in~\eqref{eq:common-switching} gives
\be
 \hcomp(t_0)\asymp L^{1/3}(\log L)^\beta,\qquad
 \del_t\hcomp(t_0)\asymp\hcomp(t_0)/L^2 .
\ee
Thus in both cases $\hcomp(t_0)=o(L)$ and $\del_t\hcomp(t_0)=o(L^{-1})$. Since $\hsub(t_0)=o(L)$ and $e^{-\hstop(t_0)}=o(1)$, the initial Kasner condition and both coefficient and ridge margins follow.

The rescaled components are uniformly bounded on a fixed complex neighborhood. Choosing the arc on a slightly larger interval gives the same estimates for $p(u+\theta)$ with $|\theta|$ small, normalizing $\lambda$ at $p(\theta)$. Cauchy's estimates give a common Gevrey radius also for one derivative in $\theta$.
\Needspace{9\baselineskip}
Finally, since $\ve_3 u=1$, $\ve_1 u=\ve_2 u=0$ and $\ve_3\vbtot=0$, we have
\bse
\be
 \vb=\frac{\lambda}{L}p+\frac{\Delta-\Delta_0}{2}(1,-1,0),
\ee
\be
 G(\ve_3\vb,\ve_3\vb)=|\ve_3\vb|^2
 =\frac{\lambda^2}{L^2}|\del_u p|^2+\Obig(e^{-L}).
\ee
\ese
Here the norm is Euclidean. The lower bound on $|\del_u p|$ and the vanishing of the first two frame derivatives of $\vb$ give~\eqref{eq:three-transverse-start}.
\end{proof}

\paragraph{The velocity loss between two changes of shear.}
We now use the logarithmic regime of~\autoref{prop:three-pairs} with $\beta>2$ and $\Xi_{\vS}=\deltab\hder$. We work at the center with the initial margins, active coefficient bound and transfers up to contact specified in~\autoref{lem:lamantin-last-update} below. We use neither~\eqref{eq:three-zero-target} nor the entrance amplitudes of~\autoref{prop:wall-variation-before-stop}. Write
\bel{eq:third-wall-clock}
 S=\vS_1{}^2,\quad W=\vS_1{}^3,\quad
 \mathfrak b=-G(\barrew,\vb),\quad y=\log(1/\mathfrak b),\quad \ell(t)=\log t.
\ee
The radial bounds used in~\autoref{lem:three-speed-tail} give $\mathfrak b\asymp\vbtot$, $(2+t)^{-1}\lesssim\mathfrak b\lesssim (2+t)^{-1/2}\ell(t)^\beta$ and hence $\ell(t)\asymp1+y(t)$ throughout the observed interval. By~\eqref{bound-NGVb-corr}, $-\del_t\mathfrak b\gtrsim\Ucal_{\dom}$ and $y$ is nondecreasing. In particular $y(t_0)\to\infty$.

Suppose $r$ is an exit from wall $1$, or $t_0$ before the first such exit. Up to the next entrance at wall $1$, $W$ changes only by rapidly decreasing errors. As long as $|C_3|\geq c_0/2$, the change in $S$ at wall $3$ is bounded using
\bel{eq:third-wall-integral}
 \int_{[r,v]\cap I_3} 2|C_3|e^{-2w_3\cdot\va}\,dt
 \lesssim_{c_0}\int_r^v \Ucal_{\dom}\,dt
 \lesssim\mathfrak b(r)-\mathfrak b(v).
\ee
Here $I_A$ denotes the times spent at wall $A$. This estimate holds at the observation itself. Thus~\eqref{eq:three-transfer-table} gives, for every fixed $N$,
\be
 |S(v)-S(r)|\lesssim \mathfrak b(r)|W(r)|+O_N((2+r)^{-N}).
\ee
The error follows by summing the discarded terms from $r$ onward using the polynomial passage durations and the logarithmic count.

\paragraph{Protection of wall 3 up to the first contact.}
\begin{proposition}[Protection of wall $3$ and detection from relative shear at wall $1$]\label{prop:relative-wall-shear}
Under the provisional bounds of the preceding subsection, suppose that at the completed exits $r$ from wall $1$, for a fixed nonnegative, nonincreasing, integrable function $g$ on $[0,\infty)$,
\bel{eq:relative-wall-shear}
 \mathfrak b(r)\bigl|W(r)+\lambda_r S(r)\bigr|
 \leq g(y(r))\bigl(|S(r)|+\ell(r)^{-1}\bigr),\qquad |\lambda_r|\leq C .
\ee
Then $2C_3$ changes by $o_L(1)$ uniformly up to the observation. At the first zero of~\eqref{eq:elephant-gap} below with $\vartheta=4/5$, some completed exit at or before that time satisfies~\eqref{eq:lamantin-small-exit} below, even if the current passage is unfinished.
\end{proposition}
\begin{proof}
\noindent{\bf 1.} \emph{The last update at wall $1$.}
Work up to a possible first loss of $|C_3|\geq c_0/2$. Adding $Ce^{-y}$ to $g$ absorbs $\lambda_r S(r)$. At $r=t_0$ the bounded initial $W$ and $\ell(t_0)\asymp1+y(t_0)$ allow a further addition of $C(1+y)e^{-y}$. These changes preserve monotonicity and integrability. The preceding estimate now gives
\bel{eq:relative-wall-drift}
 |S(v)-S(r)|\lesssim g(y(r))\bigl(|S(r)|+\ell(r)^{-1}\bigr)+O_N((2+r)^{-N}).
\ee

\vskip.2cm
\noindent{\bf 2.} \emph{Integration over the observed portions of wall $2$.}
For $t\in I_2$ let $r$ be the preceding update as above. Since $g(y(r))=o_L(1)$ uniformly,~\eqref{eq:relative-wall-drift} bounds $|S(r)|$ by $C(|S(t)|+\ell(r)^{-1})$. The active margin gives $|S(t)|\gtrsim1/\ell(t)$. Using~\eqref{eq:relative-wall-shear} and the rapid error in $W(t)-W(r)$, we obtain
\bse
\bel{eq:relative-wall-charge}
\begin{aligned}
 \mathfrak b(t)\frac{|W(t)|}{|S(t)|}
 &\lesssim e^{y(r)-y(t)}\frac{1+y(t)}{1+y(r)}g(y(r))
            +(1+y(t))e^{-y(t)}\\
 &\lesssim g(y(t)/2)+(1+y(t))e^{-y(t)/2}.
\end{aligned}
\ee
For the last inequality split at $y(r)=y(t)/2$. Above this level the ratio is bounded and monotonicity applies. Below it use the exponential factor and boundedness of $g$ for $y(r)\geq1$.

By~\eqref{Sdom} the leading rate of $2C_3$ on $I_2$ is $e^{-2w_2\cdot\va}S W$. Its modulus is bounded by $4\Ucal_{\dom}|W/S|$. Since $\Ucal_{\dom}\lesssim\mathfrak b\,\del_t y$, integration gives
\bel{eq:relative-wall-cost}
 \sup_v |2C_3(v)-2C_3(t_0)|
 \lesssim\int_{y(t_0)}^\infty \bigl(g(x/2)+(1+x)e^{-x/2}\bigr)\,dx+o_L(1).
\ee
\ese
The last error includes the inactive and free portions. The integral tends to zero, excluding the first loss by continuity. Only the observed part of $I_2$ enters this calculation.

\vskip.2cm
\noindent{\bf 3.} \emph{Detection.}
If no exit satisfies~\eqref{eq:lamantin-small-exit} below, $|S(r)|/2>4e^{-\hstop(r)}$ at every wall $1$ update. Since $\ell(r)^{-1}\asymp e^{-\hstop(r)}$,~\eqref{eq:relative-wall-drift} gives $|S(v)|/2>3e^{-\hstop(v)}$ at free times. The initial margin handles the first interval. After the last wall $2$ update $T/2$ changes only by rapidly decreasing errors until the next wall $2$ entrance, so the same free bound holds there. During a passage the active modulus stays above $2e^{-\hstop(t)}$ by the entrance bound and the protected component estimate. Its height is at most $2\fsub(\vatot)/3$ by the switching rule and compression. Thus the active alternative in~\eqref{eq:elephant-gap} below is strict throughout that passage. This excludes a first zero.
\end{proof}

\subsection{Spatial derivatives and individual wall coefficients in dimension 3}\label{sec:three-individual}
In dimension $3$ the momentum constraint couples the shear $S=\vS_1{}^2$ and the torsion $T=\vT^1{}_{23}$. Starting from the positive coefficients of~\autoref{prop:three-start}, we follow their product and the individual factors through successive reflections. At a free time, $|ST|\geq m>0$ and $|S|\leq M_S$, $|T|\leq M_T$ give $|S|\geq m/M_T$ and $|T|\geq m/M_S$. These bounds alone give no control of the logarithmic derivatives at the next entrance. We treat those derivatives in Section~\ref{sec:three-probabilistic-bootstrap} below.

\paragraph{First spatial derivatives of the incoming normal velocity.}
\label{subsec:three-derivatives}
All spatial derivatives are taken at fixed times before restriction to the reference trajectory. In particular we do not differentiate the entrance time.
\begin{proposition}[Spatial derivatives of the incoming normal velocities]\label{prop:three-order-zero}
Under the geometric and velocity estimates of~\autoref{prop:impulse-gradient}, for $n=3$ and $A=1,2,3$ one has
\bel{eq:three-numerators}
 |\ve_3(l_i)u_i|\lesssim1,\qquad
 \sum_{r_i\leq v,\ A_i=A}\Bigl|\frac{\ve_3(l_i)u_i}{C_i}\Bigr|
 \lesssim\qnum(v)(\log v).
\ee
\end{proposition}
\begin{proof}
For $X=\ehat_j\vb$ the reflected defects give summable increments of $G(X,X)$. The differentiated constraint makes the flight terms in $G(\va,X)$ summable. By~\autoref{prop:single-wall-endpoints}, a reflection adds $-\log(|C_i|/\mu(l_i))\,w_{A_i}\cdot X(l_i)$ up to a rapidly decreasing error. Thus~\eqref{eq:velocity-free-input} gives $|G(\va,X)|\lesssim |G(\va(t_0),X(t_0))|+1+\qnum^2(1+\log D)$. The initial normalized norm bounds the first term by $C\rho(t_0)$. Since $\rho\asymp\sqrt D$ and $\qnum\lesssim D^{1/6}$, we obtain $|X|_{\va^{\text{unit}}}^2=G(X,X)+2G(\va,X)^2/\rho^2\lesssim1$. At entry the squared dual norm of the active wall is $2+2(w_{A_i}\cdot\va)^2/\rho^2\lesssim1$. By duality the same estimate holds for every bounded combination of the reference directions. The frame bound gives the first estimate, even at the last entrance, and $|C_i|^{-1}\lesssim1+\log D$ gives the second.
\end{proof}

\paragraph{Second spatial derivatives of the longitudinal velocity at free times.}
\begin{proposition}[Second derivative of the longitudinal velocity component in the third frame direction]\label{lem:three-second-component}
Consider a vacuum solution in the billiard-time gauge in dimension $n=3$ on a bootstrap interval of~\autoref{prop:impulse-gradient}, with the radial bounds~\eqref{eq:ann-radial} and the count~\eqref{eq:weighted-entrances}. At the reference point put $E=\ve_3=\sum_j a_j\ehat_j$, $d=2\vbtot+\vb^1$, $h=Ed$ and $X=E\vb$. With the coefficients $a_j$ frozen in the second derivative, one has at free times $D\leq 2+v<2D$
\bel{eq:three-second-component}
 2\sum_{j,k} a_j a_k\ehat_j\ehat_k d
 =\frac{h^2+\frac{15}{2}G(X,X)}{d}+\Obig(D^{1/6}).
\ee
The constant is uniform in the endpoint and the truncation for fixed initial scale $L$. It may depend on $L$. No lower bound on $G(X,X)$ is required.
\end{proposition}

\begin{proof}
\noindent{\bf 1.} \emph{Transport to the initial time.}
Let $U=P(v,t_0)$ be the ordered product of reflections in~\eqref{eq:rolling-whole-transport}. The sum of the distances at the minima is bounded as in the proof of~\eqref{eq:wall-pair-transport}. With $p=\va/\rho$, conversion from $|\cdot|_p$ to the Euclidean norm costs at most $C\vatot/\rho$. The Lorentzian transport bound in the varying positive norms costs at most $C_L\rho(v)/\rho(t_0)$ after summing these distances. The two endpoint comparisons give $\|U\|\lesssim_L(\vatot(v)/\rho(v))\rho(v)\lesssim_L D^{2/3}$ and the same holds for $U^{-1}=G^{-1}U^{\rm t}G$. The vectors $U^{-1}\vb$, $U^{-1}\ehat_j\vb$ and $U^{-1}\ehat_j\ehat_k\vb$ are bounded. Their increments are the free or reflected defects multiplied by the inverse product at the later selected time. By~\eqref{eq:second-free-defects}, its lower order versions and~\eqref{eq:finite-passage}, their tails decrease rapidly. Also $|U^{-1}\vb|\gtrsim D^{-4/3}$ by compression. Comparing the tail with this lower bound at a fixed sufficiently late selected time gives a uniform positive lower bound thereafter. The first selected time beyond a fixed time is bounded in terms of that time by~\eqref{eq:finite-passage}. For the scaled data $|\vb(t_0)|\asymp L^{-1}$. If the defects decrease rapidly uniformly in $L$ with at most polynomial prefactors and the initial frame comparisons are uniform, summing from $2+t_0\asymp L^2$ gives $|U^{-1}\vb|\gtrsim L^{-1}$ and polynomial bounds in $L$ for the transported derivatives with polynomial initial bounds. Otherwise we use only the fixed-$L$ conclusion.

\vskip.2cm
\noindent{\bf 2.} \emph{The one transverse direction.}
Put $Z=\sum_{j,k}a_j a_k\ehat_j\ehat_k\vb$ and use a bar for transport by $U^{-1}$. Up to rapidly decreasing errors, the Hamiltonian constraint at free times gives
\be
 G(\bar\vb,\bar\vb)=G(\bar\vb,\bar X)=0,\qquad G(\bar\vb,\bar Z)=-G(X,X).
\ee
Indeed we differentiate at fixed times with the $a_j$ frozen. The wall terms and their first two derivatives are rapidly decreasing there by separation, the free heights and the fixed orders of~\eqref{eq:velocity-shifts}. We can therefore replace $\bar\vb$ by a future null vector $b$ with rapidly decreasing error. Complete it to a uniformly bounded null frame $b,N,H$ with $G(b,N)=-1$ and $H$ a unit spacelike vector orthogonal to both. Such a frame is obtained by taking the opposite null direction relative to a fixed time axis and rescaling. To the same accuracy we have the following expansions with bounded coefficients
\be
 \bar X=xH+y b,\qquad \bar Z=x^2N+zH+\zeta b,\qquad x^2=G(X,X).
\ee
For $V=(1/2,3/2,3/2)$ one has $G(-V,\vb)=d$ and $G(V,V)=-15/2$. Write $c=G(-V,UH)$ and $k=G(-V,UN)$. The norm of $V$ gives $2dk=c^2+15/2$ up to rapidly decreasing errors. Since $d\lesssim D^{-1/3}$ and $|k|\lesssim D^{2/3}$, we have $|c|\lesssim D^{1/6}$. Since $h=xc+yd$ and $x,y,z,\zeta$ are bounded for fixed $L$, we have
\be
 2x^2 k=\frac{h^2+\frac{15}{2}G(X,X)}{d}-2xyc-y^2d
 \quad\text{up to rapidly decreasing errors}.
\ee
Adding $2zc+2\zeta d$ gives $2G(-V,Z)$ with an error bounded by $C_L(|c|+d)$ in~\eqref{eq:three-second-component}. All errors remain rapidly decreasing since $d^{-1}$ and both transport norms grow at most polynomially.
\end{proof}

\paragraph{Directional derivatives from the two traces of a completed reflection.}
Put $E=\ve_3(l_i)$ and $F=\ve_2(l_i)$.
Put $\widetilde t_i=2+l_i$, $\ell_i=\ell_{\log}(l_i)$ and $f_i=-u_i/C_i$. Use the notation of Section~\ref{sec:three-exact-transfers} and the transfer estimates under the hypotheses of~\eqref{eq:upper-transfer}.
At walls $2$ and $3$ the value of $W$ is unchanged up to the stated errors. Consequently the entries $2\Delta_i C_3=I W$ at wall $2$ and $\Delta_i S=-I W$ at wall $3$ hold also on an observed portion with $I=I_i(v_i)$, by~\eqref{eq:upper-transfer}. Both changes are estimated by the same sum~\eqref{eq:three-weighted-W} in the proof of the first contact criterion in~\autoref{lem:lamantin-last-update} below.

For later use we record the two directional estimates at $x_*$ for a completed passage whose two traces satisfy the bootstrap bounds.
\bel{eq:three-two-traces}
 |Y f_i|\lesssim \bar q_i^{\gamma_{\rm b}},\qquad
 |u_i Y\log|C_i||\lesssim \bar q_i^{2\gamma_{\rm b}},
 \qquad
 Y\in
 \begin{cases}
 \{F,E\},& A_i=1,\\
 \{\ve_1,E\},& A_i=2,\\
 \{\ve_1,F\},& A_i=3 .
 \end{cases}
\ee
At wall $1$ take the shear entries $(1,2)$ and $(1,3)$. At wall $m=2,3$ take the torsion entries $(m-1,j,m)$ with $j\ne m$, using antisymmetry when necessary. In each case the two entries of~\eqref{eq:spatial-impulse-operator} in~\eqref{eq:upper-transfer} give the first estimate since $|f_i|\lesssim\ell_i/\sqrt{\widetilde t_i}$ and the algebraic terms cost $\Obig(\bar q_i^{\gamma_{\rm b}})$. For the second we use $u_iY\log|C_i|=Yu_i+C_iYf_i$ and $|C_i|\lesssim\bar q_i^{\gamma_{\rm b}}$. The dual norm argument following~\eqref{eq:three-numerators} gives $|Yu_i|\lesssim1$ for each of the indicated fields. With a bound $M_D\geq1$ for both traces and $|Yu_i|\lesssim1$, the same argument gives $|Yf_i|\lesssim M_D$ and $|u_iY\log|C_i||\lesssim M_D^2$. The summability of~\eqref{eq:three-algebraic-series} controls the algebraic remainder in~\eqref{eq:three-signed-increments} only. For the individual factors we distinguish the estimates on the two traces. In particular neither trace estimate gives a bound at a future exit.

\subsection{Individual bounds between successive updates of shear and torsion}
At wall $1$ the transfer changes $S$ and protects $T$. At wall $2$ the roles are reversed. There is one further contribution to $S$, from wall $3$. Its sign and its total size can be read off from the incoming data without counting the visits to this wall.

\begin{lemma}[One-sided control of the shear between visits to wall $1$]\label{lem:three-one-sided-drift}
Use the radial estimates and transfers of Section~\ref{sec:three-transfers} on the observed interval at the center. Write $Z=\vatot$ and $W=\vS_1{}^3$. From a free time $r$ up to the next entrance at wall $1$, or the observation if earlier, put
\bel{eq:three-wall-three-mass}
 J(r,v)=\int_{[r,v]\cap I_3}2|C_3|W_3\,dt .
\ee
While $|C_3|\geq c_0/2$, put $\sigma=\operatorname{sgn} C_3(r)$. Then for every fixed $N$,
\bse
\bel{eq:three-drift-signed}
 S(v)=S(r)-\sigma W(r)J(r,v)+O_N(r^{-N}),\qquad
 0\leq J(r,v)\lesssim_{c_0} Z(r)^{-1}.
\ee
If $S(r)\ne0$, writing $x_+=\max(x,0)$, we obtain
\bel{eq:three-drift-sided}
 |S(v)|\geq |S(r)|-
 \bigl(\sigma\operatorname{sgn}(S(r))W(r)\bigr)_+ J(r,v)-C_N r^{-N}.
\ee
\ese
Independently, from any free time $s$ up to the next entrance at wall $2$ one has $T(v)=T(s)+O_N(s^{-N})$.
\end{lemma}
\begin{proof}
The transfer table~\eqref{eq:three-transfer-table} preserves $W$ at walls $2,3$ and $T$ at walls $1,3$, up to rapidly decreasing errors. The logarithmic count and polynomial durations allow summation from either starting time. Only wall $3$ contributes to the change of $S$ after $r$. Its integral has sign $\sigma$ by continuity.

For the size of the integral we sharpen the null edge estimate in the proof of~\autoref{lem:corrected-three-variation}. Since $\va^3\geq Z/3$ and $\rho^2\geq 2\va^3(\va^1+\va^2)$, the bound on $Y$ gives
\bel{eq:three-null-edge-sharp}
 0\leq -G(w^3,\vb(r))
 \leq 2Y(r)\frac{\va^1(r)+\va^2(r)}{\rho(r)^2}
 \leq \frac{3Y(r)}{Z(r)} .
\ee
Integrate $\del_t G(w^3,\vb)=2C_3^2W_3$ up to rapidly decreasing errors from $r$ to $v$. The final pairing is nonpositive. Dividing by the lower bound for $|C_3|$ on $I_3$ gives the estimate for $J$, including a partial last visit. In particular replacing $W$ by $W(r)$ in the integral costs only a rapidly decreasing error. Multiplication by $\operatorname{sgn}(S(r))$ now gives~\eqref{eq:three-drift-sided}.
\end{proof}

\paragraph{Detection at a free observation.}
Take $r,s$ to be the last completed exits at walls $1,2$, respectively, using $t_0$ for an empty list. If $|T(v)|\leq 2e^{-\hstop(v)}$, then $|T(s)|\leq 2e^{-\hstop(s)}+C_Ns^{-N}$. If $|S(v)|\leq 2e^{-\hstop(v)}$ but $|S(r)|> 4e^{-\hstop(r)}$, the logarithmic family and~\eqref{eq:three-drift-sided} imply, for large $L$,
\bel{eq:three-adverse-sign}
 C_3(r)S(r)W(r)>0,\qquad
 |W(r)|\gtrsim_{c_0} Z(r)|S(r)|.
\ee
Indeed the drift must account for at least half the initial modulus up to a negligible error. These alternatives concern the last update of each factor separately. During a visit to wall $1$ or $2$ only the protected factor is covered by the corresponding estimate.

\paragraph{Individual exit values along an alternation of walls 1 and 2.}
The protected factor at a reflection is known before the exit. We first estimate it from the preceding reflections, keeping the signs of the changes of the product. A constant error in a quadratic approximation to the product should cost nothing, since it can be included in the constant term.

\begin{proposition}[Individual coefficients up to the last completed reflection]\label{prop:individual-alternating-exits}
At the successive free cuts of an alternation write $P_i=S_iT_i$, starting at cut $0$. Include the preceding free flight in each step. Let $D_i^-,D_i^+$ be the two values of the protected factor, $T$ at wall $1$ and $S$ at wall $2$. For any prefix through cut $m$ with nonzero products put
\bse
\bel{eq:exit-product-variation}
 \begin{aligned}
 p&=\min_{0\leq i\leq m}|P_i|,\qquad
 A=\max_{1\leq i\leq m}\bigl|\log |P_i/P_{i-1}|\bigr|,\\
 B&=\sum_{i=1}^m|P_i-P_{i-1}-(z_i-z_{i-1})|,\qquad
 R=\sum_{i=1}^m\bigl|\log|D_i^+/D_i^-|\bigr|,
 \end{aligned}
\ee
where $z_i$ is any quadratic polynomial in $i$ and empty maxima and sums are zero. With a numerical constant $C$, set $M=|\log|S_0/T_0||+C(A+B/p)+2R$. For $0\leq j\leq m$ both $|S_j|$ and $|T_j|$ lie in
\bel{eq:exit-both-factors}
 \bigl[\,|P_j|^{1/2}e^{-M/2},\,|P_j|^{1/2}e^{M/2}\,\bigr].
\ee
At the next completed reflection denote the updated factor by $Z^+$ and the protected one by $D^+$. Then
\bel{eq:exit-last-factor}
 |Z^+|\geq
 \frac{|P_{m+1}|}{\sqrt{|P_m|}\,e^{M/2}+|D^+-D_{m+1}^-|}.
\ee
\ese
No quantity in $M$ uses the last reflection in~\eqref{eq:exit-last-factor}.
\end{proposition}
\begin{proof}
\noindent{\bf 1.} \emph{Variation of the logarithmic error.}
Shift $z$ by a constant so that $z_0=P_0$. Write $\eta_i=P_i-z_i$ and $g(x)=\log\max(p,|x|)$. Its almost everywhere derivative $k(x)=\mathbf1_{\{|x|>p\}}/x$, taken to be zero at the origin, has supremum $1/p$ and total variation $4/p$. The logarithmic error is
\bel{eq:exit-log-error}
 g(P_i)-g(z_i)=\int_0^{\eta_i} k(z_i+s)\,ds .
\ee
Changing the upper endpoint in consecutive integrals costs at most $B/p$ in total. For the remaining differences integrate over $[-B,B]$, since $|\eta_i|\leq B$. At each fixed $s$ the list $z_i+s$ has at most two monotone pieces, so the sum of absolute differences of the integrands is at most $8/p$. Thus the total variation in~\eqref{eq:exit-log-error} is at most $17B/p$, independently of $m$ and even if $z$ vanishes at a cut.

\smallskip
\noindent{\bf 2.} \emph{Alternating increments.}
The increments $g(z_i)-g(z_{i-1})$ split into a bounded number of monotone lists. Indeed split the real line at the roots of $z(x)=\pm p$ and $z(x-1)=\pm p$, ignoring identical equalities. On each interval the derivative of the difference is zero or a rational function with numerator of degree at most three. Splitting at its isolated zeros proves the assertion. Pairing successive terms on each list bounds any partial alternating sum by a numerical multiple of the largest absolute increment, which is at most $A+17B/p$. Step~{\bf 1} gives the same bound up to a numerical factor for the actual logarithms.

\smallskip
\noindent{\bf 3.} \emph{Recovering each factor.}
The change in $\log|S/T|$ equals $\log|P_i/P_{i-1}|-2\log|D_i^+/D_i^-|$ at wall $1$ and its negative at wall $2$. The alternating signs therefore give $|\log|S_j/T_j||\leq M$. This proves~\eqref{eq:exit-both-factors}. At the next exit use $|P_{m+1}|=|Z^+D^+|$ and the upper bound for $|D_{m+1}^-|$ at cut $m$. No division by the new product is needed.
\end{proof}

\paragraph{The incoming quantity at the last reflection.}
At either wall the completed transfer~\eqref{eq:three-cancellations} and $\Delta_i d=u_i$ give, with the errors of that transfer,
\bel{eq:exit-product-incoming}
 P_{m+1}=S(l_i)T(l_i)+2E u_i-2u_i\chi_i+\mathcal R_i .
\ee
Here $i$ indexes the last reflection and $E=\ve_3(l_i)$ acts at fixed time. Thus a first small updated factor forces the incoming expression in~\eqref{eq:exit-product-incoming} to lie within $|\mathcal R_i|$ plus the prescribed threshold times the denominator of~\eqref{eq:exit-last-factor} of zero. On an unfinished passage only the protected factor is transported in this way, and~\eqref{eq:partial-Q-three} retains the observed integral. The estimate does not exclude cancellation in~\eqref{eq:exit-product-incoming}.

\paragraph{Individual bounds across changes of the protected coefficient.}
\label{subsec:three-global-switches}
At wall $3$ the change $-I W$ of the shear need not be small relative to the incoming shear. We include it in the observed product. The torsion is protected at both walls $1$ and $3$, so the same comparison applies through any number of visits to these two walls until wall $2$ intervenes.

\begin{proposition}[Individual bounds from the products at changes of the protected coefficient]\label{prop:three-global-switches}
Start at a free cut with $S_0T_0\ne0$. Group consecutive visits to walls $1,3$ together and consecutive visits to wall $2$ together, including the intervening flights. Take the cuts at changes of group and end the last group at the observation, even inside a passage. Write $D_j=T$ in a group of the first kind and $D_j=S$ in a group of the second kind. Write $Z_j$ for the other factor, $P_j$ for the actual product at the end of group $j$, and $\delta_j$ for the change of $D_j$ across this group.

Let $d_1$ be the initial value of the first protected factor. Compute
\bse
\bel{eq:three-switch-prediction}
 d_{j+1}=P_j/d_j,\qquad
 \mathcal A_j=\sum_{i=1}^j|\delta_i/d_i|.
\ee
At the first zero of a product stop after computing $d_{j+1}$. Take $\mathcal A_0=0$. At every endpoint with $\mathcal A_j<1$ we have, for the values at that endpoint,
\bel{eq:three-switch-factor-bounds}
 \begin{aligned}
 (1-\mathcal A_j)|d_j|&\leq |D_j|\leq |d_j|/(1-\mathcal A_j),\\
 (1-\mathcal A_j)|d_{j+1}|&\leq |Z_j|\leq |d_{j+1}|/(1-\mathcal A_j).
 \end{aligned}
\ee
\ese
The same estimates apply inside a group by truncating it there. No intermediate product inside an earlier group enters the denominators.
\end{proposition}

\begin{proof}
Initially the ratio of the protected value to its prediction is one. At the end of group $j$ this ratio has changed by $\delta_j/d_j$. If the incoming ratio is in $[1-\mathcal A_{j-1},(1-\mathcal A_{j-1})^{-1}]$, with $\mathcal A_0=0$, the outgoing ratio belongs to $[1-\mathcal A_j,(1-\mathcal A_j)^{-1}]$. Indeed the increase of the upper endpoint is at least $\mathcal A_j-\mathcal A_{j-1}$. This interval is invariant under inversion. Since the two products agree exactly, the ratio for the updated factor is the inverse ratio whenever $P_j\ne0$. This factor becomes the protected one at the next change. If $P_j=0$, the protected factor is nonzero and the updated factor vanishes. This proves both estimates without dividing by the terminal product.
\end{proof}

\paragraph{Summation up to the first small predicted value.}
Use the free and observed transfers of~\eqref{eq:three-transfer-table} with their rapidly decreasing errors on the history reached. The change $\delta_j$ consists only of such errors, also at wall $3$. For example, stop at the first group whose incoming prediction has modulus below $e^{-\hstop}$ at its starting time. Through all preceding groups, $\mathcal A_j=O_N(t_0^{-N})$ for each fixed $N$ in the logarithmic family. Indeed each error at time $v$ is multiplied by at most $e^{\hstop(v)}\lesssim\log v$, by monotonicity. Summing by dyadic intervals uses only the logarithmic count and the rapid tails of the flight errors. This argument uses no lower bound for the actual updated factor. In an unfinished group the estimate for the protected factor uses only its incoming prediction and the observed error.

\paragraph{Signed comparison over the whole history.}
For a prefix with nonzero products let $P_0=S_0T_0$ and let $\sigma_j=1$ for protection of $T$, $-1$ for protection of $S$. The predicted logarithm of the absolute ratio is
\bel{eq:three-global-predicted-log}
 \log|S_0/T_0|+\sum_{j=1}^m\sigma_j\log|P_j/P_{j-1}|.
\ee
By~\eqref{eq:three-switch-factor-bounds} its error is at most $-2\log(1-\mathcal A_m)$ when $\mathcal A_m<1$. In particular no separate sum of the absolute logarithmic changes of $S$ at wall $3$ is required.

Partition the indices into consecutive lists and on each list $a<j\leq b$ fit a quadratic $z$ with $z_a=P_a$. Put $p=\min_{a\leq j\leq b}|P_j|$ and $B=\sum_{a<j\leq b}|\Delta P_j-\Delta z_j|$, where $\Delta$ is the backward difference. With $g(x)=\log\max(p,|x|)$ on this list, Step~{\bf 1} of~\autoref{prop:individual-alternating-exits} gives
\bel{eq:three-switch-total-error}
 \biggl|\sum_{j=1}^m\sigma_j\log|P_j/P_{j-1}|
 -\sum_{\rm lists}\sum_{a<j\leq b}\sigma_j
       \bigl(g(z_j)-g(z_{j-1})\bigr)\biggr|
 \leq 17\sum_{\rm lists} B/p .
\ee
Thus the signs of the fitted contributions are retained across changes of list. A single step can always be retained exactly by linear interpolation. In particular a passage through wall $3$ cannot simply be deleted from the product data.

\subsection{The incoming product and the geometry of the unfolded strips}
\label{subsec:three-run}
\paragraph{A first small product as a condition on the incoming velocity derivative.}
For a completed reflection at wall $1$ or $2$, set $X=E\vb(l_i)$ and $P=ST$. By~\eqref{eq:exit-product-incoming}, a necessary condition for $|P(r_i)|\leq\tau_i$ is
\bel{eq:three-incoming-strip}
 \bigl|w_{A_i}\cdot X+P(l_i)/2-u_i\chi_i\bigr|
 \leq (\tau_i+|\mathcal R_i|)/2 .
\ee
At wall $1$, $\chi_i=ET/T-2\vT^1{}_{13}$ since $C_1=T/2$. In particular the derivative of the denominator contributes $-2u_i ET/T$ to the product increment. The factor $T$ in $ST$ removes one inverse power. The corresponding term at wall $2$ is $-2u_i ES/S$. Equivalently, on the single-wall passage at wall $1$, $E,T,\vT^1{}_{13}$ are fixed and~\eqref{eq:partial-Q-three} gives
\bel{eq:three-strip-invariant}
 ST-2Ed+2d\bigl(ET/T-2\vT^1{}_{13}\bigr)=\mathrm{constant}.
\ee
Indeed $\Delta d=-CI$ and $\Delta Q=2CI\chi_i$. This identity holds also before the exit. At wall $2$ the change of $H$ in~\eqref{eq:partial-Q-three} must be retained.

\paragraph{Width after unfolding.}
For clarity consider first the exact reflection model with the incoming offset $P(l_i)/2-u_i\chi_i$ fixed. Let $U$ be the incoming product of reflections and put $X=U X_0$. Here $X_0$ is the pullback of the chosen derivative, which need not be the same initial direction at different cuts. In the full derivative space the normal $w_{A_i}U$ has Euclidean norm bounded below since its squared dual Lorentzian norm is $2$. On the tangent plane to the null cone at the initial velocity the bound takes a different form. In fixed Lorentz coordinates write the normalized initial null direction as $K=(1,\omega)$, $|\omega|=1$, and take $N=(0,\omega^\perp)$ with $\omega^\perp$ a unit perpendicular. Then
\bel{eq:three-strip-tangent}
 \bigl|(w_{A_i}UK,w_{A_i}UN)\bigr|
 \gtrsim (1+\|U^{-1}\|)^{-1}.
\ee
Indeed $U$ maps the initial tangent plane onto the tangent plane at $UK$. In an orthonormal spatial basis with first axis along the spatial part of $UK$, write the wall covector as $(c_0,c_1,c_2)$. Its restriction to the latter plane has squared Euclidean norm $(c_0+c_1)^2/2+c_2^2$. If $|c_2|\geq1$ this suffices. Otherwise $|(c_1+c_0)(c_1-c_0)|=|2-c_2^2|\geq1$ and the wall components are uniformly bounded. Pull a unit maximizing vector back by $U^{-1}$ and normalize. This proves~\eqref{eq:three-strip-tangent}.

On a fixed bounded disk in the initial tangent plane the area cut out by~\eqref{eq:three-incoming-strip} is therefore at most
\bel{eq:three-strip-area}
 C\min\bigl(1,(\tau_i+|\mathcal R_i|)(1+\|U^{-1}\|)\bigr)
\ee
for a fixed error bound, by integration perpendicular to the strip.

\paragraph{Averaging over the initial direction for a fixed reflection matrix.}
There is a sharper estimate when the whole circle of directions is integrated with the same $U$. Rotate the initial spatial axes so that $w_{A_i}U=(c,R,0)$ with $R^2-c^2=2$. For $\omega=(\cos\theta,\sin\theta)$ the squared norm of the two coefficients in~\eqref{eq:three-strip-tangent} is
\bel{eq:three-strip-circle}
 (c+R\cos\theta)^2+R^2\sin^2\theta
 =(R-|c|)^2+4R|c|\sin^2\bigl((\theta-\theta_*)/2\bigr),
\ee
where $\theta_*$ minimizes the expression. Its inverse square root has integral at most $C\log(2+R)/R$. Indeed for $R\geq2$ use $R-|c|=2/(R+|c|)$ and integrate $(R^{-2}+R^2|\theta-\theta_*|^2)^{-1/2}$ over one period centered at $\theta_*$. For smaller $R$ the denominator is bounded away from zero. Thus for strip half-width at most $\tau$ the integrated area is at most $C\tau\log(2+R)/R$, uniformly in the offset even if it depends on $\theta$, provided it is constant on each derivative disk. For one prescribed sequence this gives a summable bound for widths $q^{-1-\epsilon}(2+l_q)^{-1/2}$ by using $l_q\geq t_0$ and the uniform bound on the integral. The estimate is for area times angular measure, without normalization by the size of an itinerary interval.

\begin{proposition}[Summation over distinct unfolded wall normals]\label{prop:three-unfolded-normal-count}
In the coordinates of~\eqref{eq:three-strip-circle}, let $\alpha=w_AU$ range over distinct unfolded wall covectors. Write $R_\alpha$ for the spatial length of $\alpha$. For $H\geq1$ and any $\eta>0$,
\bel{eq:three-unfolded-count}
 \#\{\alpha:H\leq R_\alpha<2H\}\lesssim_\eta H^{1+\eta}.
\ee
On a fixed bounded disk of tangent coordinates, integrate area against angular Lebesgue measure. For each $\alpha$ allow any measurable set of angles and one strip at each such angle, with normal $(\alpha K,\alpha N)$ and arbitrary measurable offset depending on the angle. If the half-widths are bounded by $bR_\alpha^{-\gamma}$, $\gamma>0$, the measure of the union over all these normals is at most $C_\gamma b$.
\end{proposition}
\begin{proof}
\noindent{\bf 1.} In the original coordinates the wall covectors are integral with even component sum. Since $G^{-1}=\mathrm{Id}-\mathbf1\mathbf1^{\rm t}/2$ with $\mathbf1=(1,1,1)^{\rm t}$, each $G^{-1}w_A^{\rm t}$ is integral. The reflections are integral since the squared wall length is two. Thus $\alpha=(p,q,r)$ has integer entries of size $O(H)$, by the fixed coordinate change and~\eqref{eq:three-strip-circle}. Its squared length gives
\bel{eq:three-unfolded-divisor}
 (p-q-r)^2-4qr=4 .
\ee
For each of the $O(H)$ possible integers $k=p-q-r$, the pair $(q,r)$ factors $(k^2-4)/4$. When $k=\pm2$ there are only $O(H)$ pairs in the box. Otherwise the number is $O_\eta(H^\eta)$ by the divisor bound. Indeed for large primes $p'$ one has $j+1\leq 2^j\leq(p')^{j\eta/2}$, and for each of the finitely many remaining primes the ratio of the first and last quantities is bounded uniformly in $j$. Multiplying proves the bound, including both signs.
\smallskip

\noindent{\bf 2.} Integrate each strip over the entire circle using~\eqref{eq:three-strip-circle}. Its contribution on this scale is at most $Cb H^{-1-\gamma}\log(2+H)$. Apply~\eqref{eq:three-unfolded-count} with $0<\eta<\gamma$ and sum over dyadic $H$. No disjointness of the angular sets is needed.
\end{proof}

\paragraph{The time scale of the strips.}
For the stopped comparisons in~\autoref{lem:projected-wall-velocity}, the transport bound in Step~{\bf 2} of its proof and the radial bounds give $R_\alpha\lesssim\vatot(l_i)/L\lesssim (2+l_i)^{2/3}/L$. Thus $(2+l_i)^{-1/2}\lesssim L^{-3/4}R_\alpha^{-3/4}$. Even if a normal occurs at several ranks, one strip per normal and rank $q$ of half-width at most $q^{-1-\epsilon}(2+l_q)^{-1/2}$ costs in total $O_\epsilon(L^{-3/4})$ in this geometric measure, by summation first over normals and then over ranks. This calculation uses the unscaled derivative coordinates of~\eqref{eq:three-strip-tangent}.

\subsection{Conditions for persistence at successive reflections}
We keep $P=ST$ in~\eqref{eq:three-incoming-strip}. In~\eqref{eq:clean-c} the notation is $P=ST/2$.
For the projected initial law the derivative coordinates may be concentrated on much smaller sets. Moreover the offset $P(l_i)/2-u_i\chi_i$ and the pullback of $E$ depend on those coordinates. Distinct histories at the same rank with the same normal can therefore give different offsets. Their strips cannot be counted just once unless their union is controlled on each angular fiber. These issues remain even at the return $2,3,2$.

{
\paragraph{Summation on dyadic blocks.}
Use the hypotheses and the nested balls of~\eqref{eq:three-observed-free}. For logarithmic ridge thickness, the free velocity derivative bound and the bound on the frame control $|\ve_2 d|$ at the entrances through $2+l_i\leq 2D$ by $C(1+\log D)^{1+\beta/2}$. Thus~\eqref{eq:three-free-comparison} permits $M_D=C(M(2D-2)+(1+\log D)^{1+\beta/2})$, stopping the argument of $M$ at the observation. In this case~\eqref{eq:three-algebraic-series} is equivalent to the same test with $M_D$ replaced by
\be
 \sup_{\substack{v\ {\rm free}\\D\leq 2+v<2D}}
 \Bigl\|\sum_{D\leq 2+r_i\leq 2+v}\mathcal D_i f_i
       \Bigr\|_{L^\infty(\Mcal_v)},
\ee
with empty supremum zero and the same restriction to reflections. Indeed every such sum is a difference of two partial sums, restricted to the later ball. Conversely each partial sum is bounded by the sum of these suprema up to its scale. With $D=2^j$ the square root of the weight at $j$ divided by that at $k\leq j$ is at most $(1+j-k)^{1/2}2^{-(j-k)/4}$. The convolution inequality on $\ell^2$ gives the converse, shifting one scale to include a right endpoint. Thus cancellations need only be estimated within each dyadic interval for this test.
For the first test in~\eqref{eq:three-functional-tests}, group the entrances by $D\leq 2+l_i<2D$, including a last unfinished passage. Use $M_\perp\leq C M$, the bound $\|f_i\|\lesssim \ell_i U_i$ at entry and the logarithmic count. Cauchy--Schwarz gives
\be
 \Bigl(\sum_{l_i\leq t}\|f_i\| M_\perp(l_i)\Bigr)^2
 \lesssim
 \Bigl(\sum_D \frac{1+\log D}{\sqrt D}M_D^2\Bigr)
 \sum_{2D\geq 2+t_0} \frac{(1+\log D)^{3+\beta}}{\sqrt D}.
\ee
Both sums are dyadic. A uniform bound in~\eqref{eq:three-algebraic-series} therefore suffices since the second sum tends to zero as $t_0$ tends to infinity.\par

{
\begin{corollary}[Control of the shear after its last update at wall $1$]\label{cor:last-shear-update}
In dimension $3$, work at the center under the provisional hypotheses of~\autoref{prop:three-pairs} with logarithmic thickness, $\beta>2$ and $\Xi_{\vS}=\deltab\hder$. Use the initial margins, active coefficient bound up to contact and transfers of~\autoref{lem:lamantin-last-update} below, without assuming~\eqref{eq:three-zero-target} or the entrance amplitudes of~\autoref{prop:wall-variation-before-stop}. Assume the signed sum in~\eqref{eq:three-pair-shear} is $o_L(1)$ uniformly up to the observation. Then $|C_3|\geq c_0/2$. For the detection conclusion~\eqref{eq:lamantin-small-exit} it suffices in addition that
\bel{eq:last-shear-test}
 \sup_{A_j=1,\ r_j\leq t}
 \frac{\ell_j^2}{\widetilde t_j}
 \bigl|[\ve_2(l_j)\log|C_j|](x_*)\bigr|=o_L(1),
\ee
where an empty supremum is zero. In particular the wall $1$ bound in~\eqref{eq:lamantin-pair-direction} suffices for this additional test.
\end{corollary}
\begin{proof}
\noindent{\bf 1.} \emph{The cost of the earlier reflections.}
Write $Z(v)=\vatot(v,x_*)$, $\ell(v)=\log v$ and $\mathfrak b(v)=-G(\barrew,\vb(v,x_*))$ as in~\autoref{lem:three-speed-tail}. We have $\mathfrak b\asymp\del_v Z$ and $\mathfrak b$ is nonincreasing by~\eqref{bound-NGVb-corr}. Indeed $\barrew=(1/2,3/2,5/2)$ belongs to $\Chamberred(w)$. On a complete reflection the drop of $\mathfrak b$ is $-u_j(x_*)$ up to rapidly decreasing errors by the reflection law. The spatial oscillation of $u_j$ is rapidly decreasing as well. Since $v/\ell(v)$ is increasing with derivative at most $1/\ell(v)$ and $\widetilde t_j\asymp l_j$, integration by parts gives
\bel{eq:last-shear-speed}
 \sum_{r_j\leq r}\frac{\widetilde t_j U_j}{\ell_j}
 \lesssim 1+\frac{(2+t_0)\mathfrak b(t_0)}{\ell(t_0)}
       +\int_{t_0}^r\frac{\del_v Z(v)}{\ell(v)}\,dv
 \lesssim \frac{Z(r)}{\ell(r)} .
\ee
Here the sum is over complete reflections. Monotonicity gives $(v-t_0)\mathfrak b(v)\lesssim Z(v)-Z(t_0)$, while $(2+t_0)\mathfrak b(t_0)\lesssim Z(t_0)$ by the initial scaling. Hence $(2+v)\mathfrak b(v)\lesssim Z(v)$. Where $v\leq\sqrt r$, the contribution is $O(r^{1/3})$ since $Z(v)\lesssim(2+v)^{2/3}$. Elsewhere $\ell(v)\geq\ell(r)/2$, and $Z(r)\gtrsim\sqrt{2+r}$.

\vskip.2cm
\noindent{\bf 2.} \emph{The shear at the last update.}
Since $2C_3=\vS_2{}^3$, the signed estimate and~\eqref{eq:three-pair-shear} protect $C_3$ by continuity, including on an unfinished passage. Fix a free time $v$ and let $r$ be the last completed exit at wall $1$ through $v$, or $t_0$ if there is none. Write $W=\vS_1{}^3$. The transfer~\eqref{eq:three-transfer-table} and the quotient rule for $f_j=-u_j/C_j$ give
\bel{eq:last-shear-trace}
 \frac{\ell(r)}{Z(r)}
 \Bigl| W(r)+
    \sum_{A_j=1,\ r_j\leq r} f_j[\ve_2(l_j)\log|C_j|](x_*)\Bigr|=o_L(1).
\ee
Indeed, the initial value and the terms containing $\ve_2(l_j)u_j$ cost at most a fixed power of $\ell(r)$ before multiplication, by the free velocity bound and the logarithmic count. The algebraic terms cost at most $C\sum_{r_j\leq r}\ell_j U_j(1+\Xi_{\vS}(l_j))$. This is bounded by $(2+r)^{1/3}$ times a fixed power of $\ell(r)$ since $U_j\lesssim\widetilde t_j^{-1/2}$ and $\hder(l_j)\lesssim\widetilde t_j^{5/6}$. The free errors and the errors of the transfers are summable. Using $|f_j|\lesssim\ell_j U_j$ in~\eqref{eq:last-shear-trace}, we conclude from~\eqref{eq:last-shear-test} and~\eqref{eq:last-shear-speed} that $\ell(r)|W(r)|/Z(r)=o_L(1)$.

\vskip.2cm
\noindent{\bf 3.} \emph{The remaining visits to wall $3$.}
Apply~\autoref{lem:three-one-sided-drift} from $r$ to $v$. The estimate for $J(r,v)$ and Step~{\bf 2} give
\bel{eq:last-shear-after}
 \ell(r)|S(v)-S(r)|\lesssim
 \frac{\ell(r)}{Z(r)}|W(r)|+o_L(1)=o_L(1).
\ee
For $T$ the transfers after the last exit at wall $2$ have only rapidly decreasing errors. These estimates give the bound needed in place of~\eqref{eq:lamantin-update-tail}. Indeed, if no observed exit satisfies~\eqref{eq:lamantin-small-exit} below, the last updated modulus exceeds $4e^{-\hstop(r)}$ at its update. The loss is $o_L(1)/\ell(r)$ for $|S|/2$ and rapidly decreasing for $|T|/2$, using the respective update times. Thus both moduli exceed $3e^{-\hstop(v)}$ at free times, by the initial margins if there has been no update. On an unfinished passage the active modulus stays above $2e^{-\hstop(v)}$ by the protected component estimate. Its height is at most $2\hsub(v)/3\leq 2\fsub(\vatot(v))/3$. The active alternative in~\eqref{eq:elephant-gap} below is therefore strict up to the observation. This excludes first contact without using a future exit.
\end{proof}

\paragraph{The inactive torsion component.}
The signed difference in~\eqref{eq:three-pair-torsion} is used for the uniform bound on $\vT^1{}_{13}$. For the cost of inserting this component into a subsequent wall integral we have a weaker estimate directly. Under the same provisional bounds and with $|\vT^1{}_{13}(t_0)|\lesssim1$, we obtain for some fixed $m$
\bse
\bel{eq:relative-torsion-growth}
 |\vT^1{}_{13}(v)-\vT^1{}_{13}(t_0)|
 \lesssim (2+v)^{1/3}\ell(v)^m,\qquad
 \sum_{l_i\leq v}|I_i(v_i)\vT^1{}_{13}(l_i)|=o_L(1).
\ee
Indeed, the two algebraic changes in the proof of~\autoref{prop:three-pairs} involve $\vT^1{}_{12}$ and $\vT^2{}_{13}$. Through the observation their combined cost is at most
\bel{eq:relative-torsion-cost}
 C\sum_{l_i\leq v}\ell_i U_i(1+\Xi_{\vS}(l_i))+o_L(1)
 \lesssim (2+v)^{1/3}\ell(v)^m .
\ee
\ese
Here we used $U_i\lesssim\widetilde t_i^{-1/2}$, $\Xi_{\vS}(l_i)\lesssim\widetilde t_i^{5/6}\ell_i^m$ and the logarithmic count, increasing $m$ as needed. A further integral thus costs at most $C\widetilde t_i^{-1/6}\ell_i^{m+1}$ up to rapidly decreasing errors. The logarithmic count again gives summability, also on the last passage.

\paragraph{Removing the angular derivative of the incoming velocity.}
In dimension $3$ the tangent plane to the null cone has just one angular direction. Projecting it out also removes the component of a mixed second derivative that could be amplified most by the product of reflections.

\begin{lemma}[A spatial direction with bounded relative derivative of the normal velocity]\label{lem:projected-wall-velocity}
Use the provisional estimates of~\autoref{prop:relative-wall-shear} on the stopped comparisons of~\autoref{prop:lamantin-chamber} below, with the data prepared in~\autoref{prop:lamantin-direction} below. At a reached entrance, evaluate all derivatives at fixed time $l_i$ and at $x_*$. Put $E_i=\ve_3(l_i)$, $F_i=\ve_2(l_i)$ and define
\bse
\bel{eq:projected-wall-field}
 \lambda_i^{\rm ang}=\frac{G(F_i\vb,E_i\vb)}{G(E_i\vb,E_i\vb)},\qquad
 X_i=F_i-\lambda_i^{\rm ang}E_i .
\ee
With the coefficients of $X_i$ frozen in the reference frame one has
\bel{eq:projected-wall-velocity}
 |\lambda_i^{\rm ang}|+|X_i\log(-u_i)|\lesssim 1,\qquad
 |X_i\ehat_k\vb|\lesssim L^{-1}\ell_i^{\beta/2}.
\ee
At consecutive entrances $|\lambda_{i+1}^{\rm ang}-\lambda_i^{\rm ang}|\lesssim\ell_i U_i$.
\ese
\end{lemma}
\begin{proof}
\noindent{\bf 1.} \emph{The projection.}
By Step~{\bf 2} of~\autoref{prop:lamantin-direction} below the pairings of fixed derivatives of $\vb$ are $O(B_L^{-2})$ and $G(E_i\vb,E_i\vb)\asymp B_L^{-2}$. The change of each fixed pairing multiplied by $B_L^2$ is rapidly decreasing in $\widetilde t_i$ by the exponential defect there and~\eqref{eq:lamantin-preparation}, taking $\sigma_0$ sufficiently small. The changes of $E_i,F_i$ are $O(\ell_i U_i)$ by~\eqref{eq:three-transfer-table} and~\eqref{eq:three-log-speed}. This gives both estimates on the projection coefficients.

\vskip.2cm
\noindent{\bf 2.} \emph{The two tangent vectors.}
Write $U$ for the ordered product up to $l_i$ and use a bar for its inverse applied to a vector after differentiation. We have
\bse
\be
 |\overline{\vb}|\asymp L^{-1},\qquad
 |\overline{\ehat_j\vb}|+|\overline{\ehat_j\ehat_k\vb}|\lesssim L^{-1},
 \qquad \|U\|+\|U^{-1}\|\lesssim\vatot/L .
\ee
Indeed, the two boosts in Step~{\bf 1} of~\autoref{prop:lamantin-chamber} below cost $C\rho/L$ and $C\vatot/\rho$. The initial derivative bounds follow from~\eqref{eq:elephant-seed} and~\eqref{eq:elephant-small-root} with $L/B_L\leq1$, retaining accuracy $o(L^{-1})$ in $C^2$ in the initial approximation. The transport argument of~\autoref{lem:three-second-component} sums~\eqref{eq:second-free-defects} and the lower order defects multiplied by the inverse product. Their sum is $O_N(L^{-N})$ for each $N$.

In the following identities we omit errors rapidly decreasing in $\widetilde t_i$. By the free constraint and its first derivative, $\overline{\vb}$ is null and $\overline{X_i\vb}$ is tangent to the cone. The latter is orthogonal to $\overline{E_i\vb}$ by construction. Since the latter tangent vector has squared length comparable to $B_L^{-2}$, we deduce
\be
 X_i\vb=\kappa_i\vb,\qquad |\kappa_i|\lesssim 1,\qquad
 G(\vb,X_i\ehat_k\vb)=-G(X_i\vb,\ehat_k\vb)=0 .
\ee
\ese
Indeed at the free endpoint the constraint bounds $G(\vb,\vb)$ and its first two fixed spatial derivatives by $C\exp(-c\widetilde t_i^{1/6})$. Each wall potential retains its exponential factor after differentiation, by~\eqref{eq:common-switching} and the polynomial derivative bounds. Thus, in a null frame based on $L\overline{\vb}$, correcting the null vector and the tangencies and dividing by the angular component of size comparable to $B_L^{-1}$ still gives exponentially small errors by~\eqref{eq:lamantin-preparation}. More explicitly, in the bounded null frame $K,J,N$ of Step~{\bf 3}, the $J$ component of $\overline{X_i\vb}$ is exponentially small by tangency. Pairing with $\overline{E_i\vb}$ then bounds the $N$ component by the same error times $O(B_L)$, since $|G(N,\overline{E_i\vb})|\asymp B_L^{-1}$. This division uses the local constraint. The summable transport errors in~\eqref{eq:second-free-defects} were used only to bound the transported vectors. We bound $\kappa_i$ before applying $U$ and differentiate the constraint in the indicated order for the last identity. The lower bound~\eqref{eq:three-log-speed} gives the claim for $\log(-u_i)$.

\vskip.2cm
\noindent{\bf 3.} \emph{Returning to the incoming chamber.}
Complete the corrected null vector $K=L\overline{\vb}$ to a bounded frame $K,J,N$ with $J$ null, $G(K,J)=-1$ and $N$ a unit normal to both. The transported mixed derivative lies in the span of $K,N$ to rapid accuracy, with coefficients $O(L^{-1})$. For a fixed unit future timelike vector $P$ we obtain
\be
 1+G(P,UN)^2=2G(P,UK)G(P,UJ)
 \lesssim (L\vbtot)(\vatot/L)\lesssim\ell_i^\beta .
\ee
Here we used~\eqref{eq:geometric-ridge-bounds}. Since $L\vbtot\lesssim1$ by monotonicity of $\mathfrak b$, this bounds the Euclidean norms of $UK,UN$ as required.
\end{proof}

For the test~\eqref{eq:relative-wall-shear} take $\lambda_{r_i}=\lambda_i^{\rm ang}$ at wall $1$. With $f_j=-u_j/C_j$, the preceding lemma gives, at every such exit,
\bel{eq:projected-wall-sum}
 W(r_i)+\lambda_i^{\rm ang}S(r_i)
 =-\sum_{j\leq i,\ A_j=1} f_j X_j\log|C_j|
   +O\bigl((2+r_i)^{1/3}\ell(r_i)^m\bigr)
\ee
for some fixed $m$. Indeed, the differentiated terms in the change of $W+\lambda_j^{\rm ang}S$ are $X_j f_j$ at wall $1$ and zero at the other walls by~\eqref{eq:three-transfer-table}. The term $f_j X_j\log(-u_j)$ costs $O(\ell_j U_j)$. Changing the multiplier between passages and summing the algebraic terms costs at most the bound in~\eqref{eq:relative-torsion-cost}. After multiplication by $\mathfrak b(r_i)\ell(r_i)$ the error decreases exponentially in $y(r_i)$ and can be absorbed in $g$. Thus it suffices to prove~\eqref{eq:relative-wall-shear} with the projected sum in place of its shear combination.

\paragraph{The two traces at wall $2$.}
At either free endpoint where $ST\ne0$, one has $X\log|T|=X\log|ST|-X\log|S|$. Subtract these identities with the same spatial direction $X$ at both ends. At wall $2$ the leading transfer preserves $S$. To discard its logarithmic increment one must also control the differentiated error and the inverse of $S$ at both ends. A bound on the variation of the product alone gives no such estimate.

}
}
\paragraph{The two traces during an alternation.}
For the comparison of first small exits, we use the completed transfers~\eqref{eq:three-transfer-table}--\eqref{eq:three-cancellations} and the two traces in~\eqref{eq:three-two-traces}. In a long alternation between walls $1$ and $2$ the third frame vector is protected. All spatial derivatives on these cuts are taken at fixed times. We keep the derivatives of the protected torsion as well as those of the velocity: cancellation of the velocity terms alone does not bound the changes of the individual wall coefficients.
\paragraph{The selection argument in dimension 3.}
We stop each development at the first threatened loss of a derivative estimate or of an individual wall coefficient. Sections~\ref{sec:free-three}--\ref{sec:three-product} below explain how the transfer of spatial derivatives affects the second event. Section~\ref{sec:observer-selection-three} below gives the passage to timelike observers once a set of spatial centers of positive volume has been obtained.

Section~\ref{sec:entrance-measure} gives the two measure estimates independently of the evolution. The main difficulty is to retain positive volume for arbitrarily many returns under one initial law. Sections~\ref{sec:three-logs}--\ref{sec:three-compare} separate the number of returns from the measure lost at these returns.

{For $n=3$, \autoref{prop:lamantin-concentration} below supplies the angular bound~\eqref{eq:lamantin-arc} up to the two levels in~\eqref{eq:lamantin-stops}. Using the larger count in~\eqref{eq:lamantin-relaxed} requires this bound up to the new stopping time, as specified in~\autoref{prop:lamantin-relaxed} below. For the dimension estimate in~\autoref{thm:lamantin-infinite-dimension} below we instead use a measure on continued fraction digits. The conditional bounds~\eqref{eq:lamantin-block-cost} and~\eqref{eq:lamantin-vertex-cost} replace the volume estimate for the excluded directions.} For the square-root and logarithmic thresholds, \autoref{cor:three-ridge} and~\autoref{cor:three-log-cusp} give criteria in terms of the distribution of positions up to first contact.

\paragraph{From ridge contacts to small wall coefficients.}
We use the same projected law at every stopping time. The angular concentration problem in~\autoref{sec:ridge-probability} concerns the reached directions. The additional selection of the individual active coefficients and the continuation tests require a comparison of the actual histories under that law. This comparison is developed in~\autoref{sec:three-compare} below.

\Needspace{10\baselineskip}
\section{Estimates on stopped developments in dimension \texorpdfstring{$n=3$}{n = 3}}
\label{sec:three-probabilistic-bootstrap}

We follow each development up to the first loss of a prescribed margin. At an entrance we first check the spatial derivatives required by~\autoref{prop:three-first-only}. During an unfinished bounce we use only the estimates up to the observation time. At a completed exit we check the other wall coefficient. This order distinguishes a failure of continuation at entry from a small coefficient produced by the passage. In the last subsection we compare the first such exits under the original law, without conditioning again on survival. Appendix~\ref{app:stopped} gives the auxiliary estimates used here. The proof of~\autoref{thm:lamantin-infinite-dimension} uses the two original stopping conditions~\eqref{eq:lamantin-stops} independently of the results of this section.
{
\subsection{Continuation up to the first loss of a derivative bound}

We estimate the loss at the first time at which derivatives threaten continuation, without requiring the deterministic count on all infinite histories. These estimates concern only reached portions of developments and give bounds on the fraction of centers lost at a first derivative mark. They do not establish positive volume without a separate estimate on the individual wall coefficients.

Fix $\beta>2$, one sufficiently large $L$ and the measure $\mu$ of~\eqref{eq:lamantin-one-alive}. Keep the strict and weaker levels of~\eqref{eq:lamantin-three-stops} below. We work on the provisional intervals of~\autoref{prop:continuation-observed-speeds}, with the preparation $B_L=L$, the bounds at free times for the velocity, the two frame bounds and the transfers with rapidly decreasing errors there. {We take the frozen cutoff~\eqref{eq:smaller-frozen-order} and the same $z(t)=(2+t)^{-D_0}$ as in~\autoref{prop:energy-through-restorations}.}

\paragraph{Two thresholds at the same entrance.}
Fix the accuracy index $N_{\rm acc}$ of~\eqref{eq:log-center-sum} independently of the group of times considered below. Use the weighted sum~\eqref{eq:three-mark-list} in the original reference, with $D_i=2+l_i$, $\ell_i=\log l_i$, $J_i^*=\lceil B_i\rceil$ and $B_i=C_{N_{\rm acc}}(1+y_i)\ell_i$. All spatial derivatives are taken at fixed time before evaluation at $(l_i,x_*)$.
The weight includes every order in $\Lambda_{i,*}$ and at most one more. For the preparations and stopped comparisons of~\autoref{lem:projected-wall-velocity}, use the field $X_i$ of~\eqref{eq:projected-wall-field} and set
\bel{eq:three-mark-directions}
 \Gamma_i=\mathbf1_{\{A_i=1\}}|X_i\log|C_i||,\quad
 H_i=\max\bigl(D_i^{-\nu}\Lambda_i^+,\ D_i^{-\sigma}\Gamma_i\bigr),
 \qquad \tfrac12<\sigma<1<\nu<\tfrac43 .
\ee
We mark the first entrance with $H_i\geq1$ and use $H_i<2$ on the weaker interval. The smaller threshold now concerns just one derivative at wall $1$. Projecting out the angular variation of the velocity is possible because wall $2$ changes $C_3$ by an amount proportional to $W=\vS_1{}^3$ divided by $S=\vS_1{}^2$ on a completed passage. Thus a bounded multiple of $S$ can be subtracted from $W$ in the estimate of~\autoref{prop:relative-wall-shear}.

\begin{proposition}[Continuation and detection before the first derivative mark]\label{prop:three-mark-continuation}
On the provisional intervals above the weaker derivative test implies~\eqref{eq:observed-speed-profile}. Under the initial margins and local transfer estimates of~\autoref{prop:relative-wall-shear}, at every completed exit $r_i$ from wall $1$ we have, for some $c>0$,
\bel{eq:three-mark-W}
 \mathfrak b(r_i)\ell(r_i)
 |W(r_i)+\lambda_i^{\rm ang} S(r_i)|\lesssim e^{-c y(r_i)} .
\ee
Consequently a first loss of the strict coefficient margin before a derivative mark requires an earlier completed small exit~\eqref{eq:lamantin-small-exit}. We need only the incoming trace at the first marked entrance.
\end{proposition}
\begin{proof}
\noindent{\bf 1.} \emph{The full list.}
{By~\eqref{eq:restoration-weak-mark}, the full list at the weaker threshold suffices for~\autoref{prop:energy-through-restorations}.} {We retain the trace of the next entrance by the finite endpoint criterion even if it fails the test. The relative shear estimate below still uses the original coefficient margins.}

\vskip.2cm
\noindent{\bf 2.} \emph{The relative shear.}
For each completed exit $r_i$ from wall $1$ put $D=2+r_i$. By~\eqref{eq:projected-wall-sum}, $|f_j|\lesssim\ell_j U_j$ and $U_j\lesssim D_j^{-1/2}$, we have
\bel{eq:three-mark-tail}
 |W(r_i)+\lambda_i^{\rm ang} S(r_i)|
 \lesssim D^{1/3}\log^C D+
  \sum_{j\leq i,\ A_j=1}\ell_j D_j^{\sigma-1/2}
 \lesssim (D^{1/3}+D^{\sigma-1/2})\log^C D .
\ee
Here the sum costs only a power of $\log D$ beyond its largest bound. After multiplication by $\mathfrak b(r_i)\ell(r_i)$ the two powers are $D^{-1/6}$ and $D^{-(1-\sigma)}$ up to logarithms. Since $1+y(r_i)\asymp\log D$, we obtain~\eqref{eq:three-mark-W}. For~\eqref{eq:relative-wall-shear} we still have to divide by $|S(r_i)|+\ell(r_i)^{-1}$. This costs at most $\ell(r_i)$ even at a small exit. Decreasing $c$ absorbs this logarithm and gives an integrable $g(y)=Ce^{-cy}$ without assuming an outgoing lower bound. Apply~\autoref{prop:relative-wall-shear}, which includes the observed portion of the last passage.
\end{proof}

\paragraph{The angular coordinate without a loss at the ends of intervals.}
We extend the angular increments separately between consecutive entrances. This avoids excluding neighborhoods of the boundaries of the sets of centers reaching a given radius. As in~\autoref{lem:lamantin-spatial-cutoff}, we use finite-time dependence, consistency on overlaps, the radial and local direction estimates and jointly measurable observations, here only up to the weaker tests including the derivative test.

\begin{lemma}[Extension through a moving last entrance]\label{lem:three-mark-extension}
Under these stopped estimates the conclusion of~\autoref{lem:lamantin-spatial-cutoff} holds through the first strict stop, including an entrance at which $H_i\geq1$.
\end{lemma}
\begin{proof}
\noindent{\bf 1.} \emph{Spatial dependence of the entrance test.}
Use the vertical coordinate $u$ on a segment of the box and a dyadic radial interval $[R,2R]$, starting the first interval at the initial radius. At entrance, the denominator in implicit differentiation of the cut is bounded below in modulus by~\eqref{eq:three-log-speed}, since $\dot\hsub\geq0$. The corresponding estimate at each preceding exit follows from Step~{\bf 1} of~\autoref{lem:lamantin-displacement} below. The wall is unique by separation. Thus the cuts persist locally with polynomial bounds for their spatial derivatives, using the fixed orders on the common development. In particular $|\nabla l_i|\lesssim D_i^{p+1/2}\ell_i^C$ by~\eqref{eq:velocity-shifts}.

For each component in~\eqref{eq:three-mark-list}, differentiation of the trace uses $\partial_u+l_i'(u)\partial_t$. The number of orders is bounded by a fixed power of $\log R$ by the logarithmic position bound, also for earlier cuts. With two more orders it remains below the preceding cutoff by~\eqref{eq:three-frozen-cutoff-range}. The polynomial inverse radius and the unshifted estimates bound the fields at order $d$ by $D_i^{C(d+1)}((d+2)!)^s$. At the free entrance the time derivative of $C_{A_i}$ and its spatial derivatives through these orders are rapidly decreasing. Indeed every force in the shear and torsion equations there contains a decaying wall factor, and the loss from the product rule and one further spatial derivative is at most $\exp(C(1+\log D_i)^C)$ against $\exp(-c'D_i^{1/6})$. The same estimate holds for the time derivative of the logarithm by the active margin. Differentiating $B_i$, $z_i$ and $\lambda_i^{\rm ang}$ costs only powers of $D_i$, since $G(E_i\vb,E_i\vb)\asymp L^{-2}$ by~\autoref{lem:projected-wall-velocity}. Hence the local Lipschitz constants of the reached $H_i$ are at most $\exp(C(1+\log R)^C)$, also when the integer cutoff changes.

\vskip.2cm
\noindent{\bf 2.} \emph{A weight for each completed portion.}
Put $r_i^*=\rho(l_i)$ and start with $r_0^*=\rho(t_0)$. For rank $i\geq0$ use the portion from $\max(R,r_i^*)$ to $\min(2R,r_{i+1}^*)$, taking $2R$ if reached before the next entrance. Require positive length, the three continuous weaker gaps strictly positive up to its end, and $H_j<2$ only for $1\leq j\leq i$. Denote the endpoint increment by $b_{R,i}$ and the minimum of the three weaker gaps over the past through its end by $g_{R,i}$. Step~{\bf 1} of~\autoref{lem:lamantin-spatial-cutoff}, including differentiation at the two moving endpoints, gives locally
\bse
\bel{eq:three-stopped-increments}
 |b_{R,i}|+|\partial_u b_{R,i}|\leq C e^{-cR^{1/3}} .
\ee
Use $\psi(s)=\min\{1,\max\{0,s\}\}$ and $a_R$ from Step~{\bf 2} there and extend by zero off this relatively open set the function
\bel{eq:three-stopped-extension}
 \widetilde b_{R,i}=b_{R,i}\psi(g_{R,i}/a_R)
       \min_{1\leq j\leq i}\psi(2-H_j),
 \qquad \min\varnothing=1 .
\ee
\ese
The portion ending at entrance $i+1$ does not use $H_{i+1}$. If that entrance crosses $2R$, the end of the portion is the minimum of two locally Lipschitz functions. At any boundary of the domain, either the length tends to zero or one of the gap factors tends to zero. Otherwise finite continuation and persistence of the preceding cuts extend the portion locally. At fixed $R$, an increment on a shrinking portion tends to zero by the bound on the radial derivative. At a continuous contact, or when $r_{i+1}^*=2R$, one first compares at smaller radii and then passes to the limit. No value of $H_{i+1}$ is needed. Thus the extension is continuous. Its Lipschitz estimate holds across different components by comparison at their intervening endpoints. The count of possible ranks is bounded by a power of $\log R$, so for some $c'>0$ we obtain
\bel{eq:three-stopped-boundary}
 \sum_i\operatorname{Lip}_u(\widetilde b_{R,i})\leq C e^{-c'R^{1/3}} .
\ee
Adding all extended increments preserves~\eqref{eq:lamantin-spatial-chart}. Every earlier radial interval is unchanged through the first strict stop, and the tail from the current interval has size $O(e^{-c''R^{1/3}})$. This proves the claimed approximation.
\end{proof}

\paragraph{The orders of derivatives on the reached alternations.}
Use the digit and vertex restrictions defining $G(q)$ in~\autoref{prop:lamantin-one-set} with this extended coordinate. With the phase and mass comparisons there up to the new stops, Steps~{\bf 2} and~{\bf 3} apply through the first mark. In particular~\eqref{eq:lamantin-one-count} counts only entrances actually reached. Consider the first alternation of~\autoref{prop:three-moving-orders} with last entrance $l_m$ in the group $N\leq k_m<2N$, where $k_h=\lfloor\log_2(2+l_h)\rfloor$ and $N\geq2C_1L$ is dyadic. Now $D=2+l_m$ denotes the time scale of that proposition. By~\eqref{eq:three-string-time}, $k_m-k_1\lesssim1+\log N$. Applying~\eqref{eq:lamantin-one-count} to the groups starting at $N/2$ and $N$, and using $\ell(N)=1+\log(1+N)$, gives
\bel{eq:lamantin-selected-orders}
 m\lesssim N\ell(N)^3,\qquad r\lesssim\ell(N)^4,\qquad
 \max_{\substack{h<m\\1\leq d\leq r}}
 (d-1)\log(z_h/z_{h+1})\lesssim \ell(N)^5=o(\log D).
\ee
Indeed $\log D\asymp N$ in~\eqref{eq:three-moving-orders} and the logarithm of the total radius ratio is $O(\log N)$. Thus none of the retained orders at an interior entrance is exceptional in~\eqref{eq:three-minors-radius} for large $N$. The full tensors at the last entrance are still needed through $r$, even on an unfinished passage. This is a bound on the number of orders, independent of the size of their derivatives.

\paragraph{The relative volume lost at each stop.}
Use the first mark in chronological order, testing $H_i$ at entry and marking a small exit only when completed. Give both the time index $k_i$ of the entrance. Write $S_N$ for the subset of $G$ with no mark of index below $N$, $f_N=\mu(S_N)$, and $A_N,C_N$ for the disjoint subsets first marked in $[N,2N)$ by the derivative test or a small exit, respectively. All sets are measured under the original joint law.
\bse
\bel{eq:three-stopped-relative}
 f_{2N}= f_N-\mu(A_N)-\mu(C_N),\qquad
 \mu(C_N)\leq\eta_N([-d_N,d_N]).
\ee
Here~\eqref{eq:lamantin-one-measure} lists only entrances reached up to the first mark, including the marked passage. The inequality follows from~\eqref{eq:lamantin-one-band} whenever the transfers of~\autoref{lem:lamantin-one-value} hold up to that mark. For positive $f_N$ at every finite dyadic index we have
\bel{eq:three-stopped-series}
 \mu\Bigl(\bigcap_N S_N\Bigr)>0
 \quad\Longleftrightarrow\quad
 \sum_{N\ {\rm dyadic}}\frac{\mu(A_N)+\mu(C_N)}{f_N}<\infty .
\ee
\ese
Indeed the ratios $f_{2N}/f_N$ telescope. Apply the logarithm to the product, using $-\log(1-x)\geq x$ and $-\log(1-x)\leq2x$ for $0\leq x\leq1/2$ on the tail when the series converges. No independence of successive marks is involved. Positive joint measure gives positive spatial volume with positive probability by Fubini. Passage to observers still uses the overlap, tube and momentum bounds of~\autoref{prop:liouville-surviving-centers}.

\paragraph{The finite stages.}
Under the original continuation and initial margins of~\autoref{prop:lamantin-concentration} below, the lower bound~\eqref{eq:lamantin-one-floor} still applies. To check this, stop at the earliest of a derivative mark, a small exit and contact with the original count. Through this prefix, $\xi_L\asymp L^{-1}$ by~\eqref{eq:three-transverse-start}. The comparison~\eqref{eq:lamantin-count-compare} below therefore gives~\eqref{eq:three-local-count} with the original small count constant and $L$ large. In~\eqref{eq:three-mark-list} only $d<B_i+2$ occurs. Even after adjoining the derivative of index $l$, this is within the old cutoff by~\eqref{eq:three-frozen-cutoff-range}, since $B_i$ grows at most as a power of $\ell_i$. Thus the first derivative norm in~\eqref{eq:three-block-jets} bounds $\Lambda_i^+$, and its order zero term bounds $\Gamma_i$ up to the bounded coefficients of $X_i$. At a putative first marked entrance we obtain
\be
 H_i\lesssim L^{-1/2}\max(D_i^{1/2-\nu},D_i^{1/2-\sigma})<1 .
\ee
This uses only the incoming trace. The lower bound on both coefficients used in Step~{\bf 1} of~\autoref{thm:lamantin-one-law} excludes the small exit, including an exit just after the group. In constructing $G_N^0(q)$ with the extended coordinate, Steps~{\bf 2} and~{\bf 4} of~\autoref{prop:lamantin-one-set} use only the common comparison through a putative first contact with the original count. The digit restrictions in these finite initial blocks exclude such a contact. The two-sided estimate of~\autoref{lem:three-mark-extension} preserves the lower bound for the initial length. Hence the same proof gives $f_N\geq c(1+N/L)^{-P}$.

\paragraph{Spatial level counts and the first large derivative.}
We first estimate the fraction of surviving centers lost to a large derivative. The argument below concerns the original measure restricted to the surviving set. Only the final division by $f_N$ converts the estimate into a relative loss.

\paragraph{A moment of the largest logarithmic excess.}
Fix $\tfrac12<\tau<\sigma$ and $1<\alpha<\nu$. In each group let $\mathcal I_N$ list all reached entrances with $N\leq k_i<2N$ at the three walls through the first mark, including the entrance causing it. Put
\bse
\bel{eq:three-mark-excess}
 \mathcal X_i=\log\bigl(1+D_i^{-\alpha}\Lambda_i^++D_i^{-\tau}\Gamma_i\bigr),
 \qquad \mathcal X_N^*=\max_{i\in\mathcal I_N} \mathcal X_i,\qquad \max\varnothing=0 .
\ee
On $A_N$ we have $\mathcal X_N^*\geq N\log 2\,\min(\nu-\alpha,\sigma-\tau)$. Hence for any fixed $p>0$,
\bel{eq:three-mark-moment}
 \frac{\mu(A_N)}{f_N}\lesssim_p
 \frac{1}{N^p f_N}\int_{S_N}(\mathcal X_N^*)^p\,d\mu .
\ee
\ese
It suffices that the right side be summable over dyadic $N$. For the other loss one may use~\eqref{eq:lamantin-one-test} with the list restricted to walls $1,2$ and stopped also at the derivative mark. The relative estimate for the older sets of centers cannot simply be carried over.

\paragraph{Counting levels on spatial segments.}
We reduce the moment estimate to the number of times a scalar function takes a given value. The functions for positive orders need to be tested only in a narrow interval around zero. On each regular branch of the entrance time put
\bel{eq:three-mark-fields}
 V_{i,d}(x)=\frac{z_i(x)^d}{(d!)^s}
     \bigl(\ehat^d\log|C_{A_i}|\bigr)(l_i(x),x),\qquad d\geq0 .
\ee
Here $x$ varies in the initial box and the tensor has all ordered components. For $k_i=k$ write $D=2^k$. For each of the three coordinate directions count preimages on the corresponding parallel segments, integrating over the two remaining coordinates and the original law of the preparations. Use the reached subsets in $S_N$ with $N\leq k<2N$ and the label $i$, assigning each point and label just once on a countable covering by regular branches. Count only points with nonzero derivative along the segment.

For $d=0$ let $M_{k,0}$ be the resulting count summed over directions and entrances and averaged uniformly over levels in $[-C\log D,C\log D]$ of $V_{i,0}$. For $d\geq1$ count levels of $\langle Z,V_{i,d}\rangle$ in $[-C D^{\alpha-D_0},C D^{\alpha-D_0}]$, also averaging over a standard Gaussian vector $Z$ in the tensor component space. Sum these averages over the positive orders occurring in~\eqref{eq:three-mark-list} to obtain $M_{k,+}$. The Gaussian integral computes a Euclidean norm and makes no change to the law of the data. Take the positive-order band to contain twice the upper bound in~\eqref{eq:three-mark-small-range} below, uniformly in $i,d$.

\begin{proposition}[A spatial bound for the logarithmic moment]\label{prop:three-mark-levels}
In the stopped setting above, for $p>0$ there is a fixed $C_p$ such that
\bel{eq:three-mark-levels}
 \int_{S_N}(\mathcal X_N^*)^p\,d\mu
 \lesssim_p f_N+
 N^{C_p}\sum_{k=N}^{2N-1}
 \bigl(2^{-k\tau} M_{k,0}+2^{-kD_0} M_{k,+}\bigr).
\ee
In particular~\eqref{eq:three-mark-moment} is summable if the two counts grow at most as $C_L 2^{k(\tau-\epsilon)}$ and $C_L 2^{k(D_0-\epsilon)}$, respectively, for some $\epsilon>0$.
\end{proposition}
\begin{proof}
\noindent{\bf 1.} \emph{The first large order.}
It suffices to cover $\mathcal X_N^*>\log 3$, since $\mathcal X_N^*\leq C N^C$ by the bounds in~\autoref{lem:three-mark-extension}. At a contributing entrance either $\Gamma_i>D_i^\tau$ or $\Lambda_i^+>D_i^\alpha$. In the first case $|\nabla_x V_{i,0}|\gtrsim D^\tau$ by the bounded frame coefficients and the rapid decay of the time derivative at entry. The active lower bound and the polynomial upper bound place $V_{i,0}$ in the indicated interval.

In the second case choose the least $d$ for which the term of~\eqref{eq:three-mark-list}, maximized over $l$, exceeds $D_i^\alpha/(B_i+3)$. For $d=0$ the same gradient bound follows directly from the large fixed-frame derivative, since $\alpha>\tau$. For $d\geq1$ the preceding cutoff weight equals one. Separating the last index of the order $d$ tensor yields
\bse
\bel{eq:three-mark-small-range}
 |V_{i,d}|\leq\frac{\sqrt3\, z_i D_i^\alpha}{d^s(B_i+3)},
 \qquad
 |\nabla_x V_{i,d}|\gtrsim D^\alpha/(B_i+3).
\ee
Indeed the order $d-1$ term has weight one since $d<B_i+2$. Its bound for each of the three last indices gives the first inequality after multiplying by $z_i/d^s$ and taking the Euclidean norm. For the second inequality, differentiating at fixed time adds an outer index. The resulting full tensor contains the selected terms, irrespective of the order of the reference fields. The derivative of the moving time contributes a rapidly decreasing error. The derivative of the weight costs at most $C d D_i^{p_0-1/2}\ell_i^C |V_{i,d}|$, where $p_0$ denotes the exponent $p$ of~\eqref{eq:velocity-shifts}. This is negligible by the first inequality and the choice of $D_0$ after $p_0$.

\vskip.2cm
\noindent{\bf 2.} \emph{Integration along lines.}
For Euclidean vectors $v,w$ and $|v|\leq\delta$ the Gaussian projection satisfies
\bel{eq:three-mark-random-line}
 \mathbb E\bigl(|\langle Z,w\rangle|
       \mathbf1_{\{|\langle Z,v\rangle|\leq2\delta\}}\bigr)
 \geq \bigl(\sqrt{2/\pi}-1/2\bigr)|w|.
\ee
\ese
Indeed the excluded probability is at most $1/4$ and we apply Cauchy--Schwarz. Use~\eqref{eq:three-mark-random-line} with $w$ a coordinate derivative and $\delta$ the uniform upper bound in~\eqref{eq:three-mark-small-range}. The one-dimensional area formula on the assigned sets bounds the integral of each projected absolute derivative in the band by its width times the averaged count. Dividing by the derivative lower bound costs at most $C N^C D^{-\alpha}$, leaving $C N^C D^{-D_0}$ times that count. At order zero the same argument directly costs $C D^{-\tau}\log D$ times the scalar count. The density of the reference volume is bounded on the box. Summing and using the upper bound on $\mathcal X_N^*$ proves~\eqref{eq:three-mark-levels}. The stated growth bounds give an exponentially small remainder, which absorbs the polynomial inverse of $f_N$ at fixed $L$.
\end{proof}

\subsection{Rational transfers and the measure of the first derivative loss}
The spatial count just obtained reduces the problem to large derivatives on reached subsets. We now bound their measure directly. The number of matrices enters twice, first over all directions and then at a fixed incoming direction. The second count is needed because the threshold for $\Gamma_i$ is lower.

\paragraph{Degree of the transformation along the entire sequence of walls.}
We now use the algebra of the dominant transfers to estimate the exceptional volume directly. The degrees of their denominators satisfy a linear recurrence determined by the reflections of the velocity. This allows us to start much earlier than the last long alternation.

\begin{lemma}[Degree bound in terms of the total reflection matrix]\label{lem:three-total-degree}
In dimension $3$, consider the dominant transfers~\eqref{eq:upper-transfer} at completed passages with the remainders set to zero, $I=-u_i/C_i$ and exact velocity reflections. Here $i$ denotes a wall label and $u_i=w_i\cdot\vb$. Let $U$ be the resulting product of reflections acting on column vectors. The transformed frame, torsion and shear depend only on $U$. As rational functions of the incoming fields and their coordinate derivatives, their numerators and a common denominator have degrees bounded by
\bel{eq:three-mark-degree}
 C(1+\|U\|).
\ee
For their derivatives through order $d$, one can multiply this bound by $d+1$.
\end{lemma}
\begin{proof}
\noindent{\bf 1.} \emph{The three transformations.}
Use~\autoref{lem:three-word-independence} and the notation of its proof, including $p_i=2C_i$ and the substitutions $s_i$. It remains to estimate degrees.

\vskip.2cm
\noindent{\bf 2.} \emph{A pole at one wall.}
Write $w_i^\sharp=G^{-1}w_i$ and put $a_{ij}=-G(w_i^\sharp,w_j^\sharp)$ for $i\ne j$, so $a_{12}=2$, $a_{23}=1$, $a_{13}=0$. At the prime $p=p_i$ we claim
\bel{eq:three-mark-prime}
 \operatorname{ord}_{p}(p_j\circ s_i)=-a_{ij},\qquad
 s_i s_j s_i\ \text{preserves the local ring at }p
 \quad(j\ne i).
\ee
The local ring consists of fractions with denominator not divisible by $p$. It is stable under coordinate differentiation. The commuting case is immediate. Write $u=u_i$, $v=u_j$, $f=-2u/p$, and $g,h$ for the next two parameters of $i,j,i$. Denote by $p''$ the value of $p$ after the first two steps and by $u''$ the corresponding normal velocity. Here $O(p^k)$ means divisibility in the local ring.

For $\{i,j\}=\{2,3\}$ put $\epsilon=1$ for $i=2$ and $-1$ for $i=3$. We obtain
\be
 p_j\circ s_i=p_j+\epsilon fW,\qquad
 g=\frac{-2(v+u)}{p_j+\epsilon fW},\qquad
 p''=p-\epsilon gW=-\frac vu p+O(p^2).
\ee
Thus $g=O(p)$ and $f+h$ is regular since $u''=v$. In $\mathcal B_i(-f)\mathcal B_j(g)\mathcal B_i(f)$ the frame entries involve only $g,fg$, and the shear changes are regular. This proves regularity of the torsion as well. The remaining update is $\mathcal B_i(f+h)$.

For $\{i,j\}=\{1,2\}$ let $J=Ep$ for $i=1$ and $J=Ep+2uV$ for $i=2$. Under $\mathcal B_2(f)$ the changes of $A,B$ are $-fV,\ve_1 f-fM$, and that of $T$ is $-Ef+f(\vT^1{}_{13}-\vT^2{}_{23})-f^2 V$. Hence
\bse
\be
 p_j\circ s_i=-2uJ/p^2+O(p^{-1}),\qquad
 g=p^2\frac{v+2u}{uJ}+O(p^3),\qquad
 p''=-\frac{u''}{u}p+O(p^2),\quad u''=3u+2v .
\ee
Indeed $p''=p-Eg+O(p^2)$ for $i=1$, and $p''=p-Eg-2(A-fV)g$ for $i=2$. {Indeed with $R=(v+2u)/(uJ)$ we have $Eg=2pR\,Ep+O(p^2)$ and for $i=2$ the extra term $2fVg$ contributes $-4uVRp+O(p^2)$. In both cases the coefficient of $p$ in $p''$ is $1-2RJ=-u''/u$. Thus $h=-2u''/p''=2u/p+O(1)$ and $f+h$ is regular.} For $i=1$ the conjugate $\mathcal B_i(-f)\mathcal B_j(g)\mathcal B_i(f)$ acts on the frame and torsion by $\mathcal B_2(g)$ and gives
\be
 \Delta S=-2fgV,\quad
 \Delta W=-g\ve_1 f-2f(\ve_1g-gM),\quad
 \Delta p_3=g(W+Ff+2Bf).
\ee
For $i=2$ it leaves frame and torsion unchanged and gives
\be
 \begin{aligned}
 \Delta S&=-Eg-2(A-fV)g,\qquad
 \Delta W=(F+f\ve_1)g+2(B+\ve_1 f-fM)g,\\
 \Delta p_3&=-f\Delta W=-f(Fg+2Bg)+2f^2gM-\ve_1(f^2g).
 \end{aligned}
\ee
\ese
All entries are regular, in particular the last one since $f^2g$ is regular.

{We verify that the triple substitution preserves the order of every fraction, not just regularity of its entries. Let $\mathscr A$ be the polynomial ring of the formal jets and $\Phi$ the substitution $s_i s_j s_i$. In the two noncommuting cases put
\be
 D_* = uvW\quad\text{for }\{2,3\},\qquad
 D_* = uu''J\quad\text{for }\{1,2\}.
\ee
Use the subring of fractions whose denominators modulo $p$ divide a power of $D_*$ up to nonzero constants. It is closed under coordinate differentiation by the quotient rule. Its reduction is $(\mathscr A/(p))[1/D_*]$. All entries of the triple substitution after cancellation belong to this subring. The separate parameters $f$ and $h$ can still have poles. Indeed after clearing the powers of $p$ the first denominator for $g$ reduces to a nonzero constant times $uW$ or $uJ$, and $p''/p$ reduces to $-u''/u$. These are units in the reduction. Cancellation of a power of $p$ in a regular expression divides its numerator only. For the differentiated entries one differentiates the regular expressions \emph{before} reduction, since differentiation need not preserve $(p)$.

The normal velocities $(u,u'')$ go to $(-u'',-u)$. In the first case $u''=v$ and $W$ stays fixed. In the second case $E,V$ stay fixed, and $\Phi(J)\equiv-u''J/u$ modulo $p$, by differentiating $p''=-(u''/u)p+O(p^2)$ before reduction. Thus $\Phi(D_*)$ is a unit modulo $p$ in the indicated localization. The substitution extends to the subring, since every allowed denominator still reduces to a unit. It preserves $(p)$ and induces an involution on the reduction because $\Phi^2=1$ on fractions. In particular no nonzero residue becomes zero. Factoring out the power of $p$ in the numerator and denominator of an arbitrary fraction now gives
\bel{eq:three-divisor-involution}
 \operatorname{ord}_p(\Phi f)=\operatorname{ord}_p(f)\qquad(f\ne0).
\ee
This proves~\eqref{eq:three-mark-prime} for the full jet ring.}

\vskip.2cm
\noindent{\bf 3.} \emph{The recurrence of the degrees.}
Follow the order of vanishing at each irreducible polynomial in the initial variables. After a prefix it acts on the current variables either as an ordinary prime order or as $\operatorname{ord}_{p_i}$ after one substitution $s_i$. Indeed $s_j$ is an automorphism after inverting $p_j$, so it transports every ordinary prime other than $p_j$ to an ordinary prime. At $p_j$ it gives the second case of type $j$. For a prime of type $i$ the next letter $i$ restores an ordinary prime, while $j\ne i$ preserves the type by~\eqref{eq:three-mark-prime} and $s_i^2=1$.

Let $Z_i$ be the sum of degrees of the initial primes of the second type $i$, initially zero. They are finite in number since each gives a simple zero of the current $p_i$. In the reduced fraction for $p_i$ the denominator has degree $\sum_{j\ne i}a_{ij}Z_j$ by~\eqref{eq:three-mark-prime}. The numerator has degree one more by homogeneity. Its zeros are simple and consist precisely of the primes leaving and entering type $i$ at the next letter $i$. {More explicitly, on the right of a prefix a type $i$ valuation followed by $s_j$ with $j\ne i$ is unchanged since $s_i s_j=(s_i s_j s_i)s_i$ and~\eqref{eq:three-divisor-involution} applies (trivially also in the commuting case). The types are distinct by their values on the three $p_j$. Factoring any one numerator involves only finitely many variables, and its irreducible factors remain prime on adjoining further independent jets. Its degree for the component $p_i$ is therefore $Z_i+Z_i^{\rm new}$.} Thus only $Z_i$ changes, by
\bel{eq:three-mark-divisors}
 Z_i^{\rm new}=1-Z_i+\sum_{j\ne i}a_{ij} Z_j .
\ee
Choose $\rho_*$ with $G(\rho_*,w_i^\sharp)=-1$ for all $i$. The three normals form a basis, and the recurrence gives $\sum_i Z_i w_i^\sharp=U\rho_*-\rho_*$. Every component of a single update has pole order at most two at its own wall. Hence a common denominator has degree at most $2\sum_i Z_i$, proving~\eqref{eq:three-mark-degree}. Differentiating $d$ times requires at most the $(d+1)$-st power of this denominator. At a specialization realizing a sequence with nonvanishing divisors one uses the least common multiple of the reduced denominators. Each divides the denominator obtained by substitution along that sequence and is therefore nonzero there.
\end{proof}

\paragraph{The first loss of a derivative estimate.}
We apply the degree bound at a common early entrance. The time of this entrance grows only as a power of the logarithm of the final time. This leaves enough spatial regularity for polynomial approximation before any of the later exclusions. The lower threshold for the derivative at wall $1$ requires a separate count at fixed angular direction.

\begin{proposition}[The logarithmic moment up to the first mark]\label{prop:three-mark-recent}
In dimension $3$, let $\beta>2$ and use the preparation with $B_L=L$, the strict and weaker stops, and the provisional estimates of Propositions~\ref{prop:three-mark-continuation} and~\ref{prop:three-mark-levels} and Lemma~\ref{lem:three-mark-extension}. In particular the free and single-wall comparisons are used only through the reached entrances, with the fixed orders and the growing orders of Part~\ref{part:2}. For any fixed $p>0$ and all sufficiently large dyadic $N$, one has, for some $c_p>0$,
\bel{eq:three-mark-recent}
 \int_{S_N}(\mathcal X_N^*)^p\,d\mu\lesssim_{L,p} e^{-c_p N},
 \qquad
 \sum_{N\ {\rm dyadic}}\frac{\mu(A_N)}{f_N}<\infty .
\ee
The second conclusion uses the finite-stage lower bound~\eqref{eq:lamantin-one-floor}. The estimate includes the first failing entrance, without an exit from its passage.
\end{proposition}
\begin{proof}
\noindent{\bf 1.} \emph{One early entrance on a spatial cube.}
Fix the projected datum. For $N\leq k<2N$ put $D=2^k$ and consider reached entrances $i$ with $D\le D_i<2D$. Let $N^{M}$ bound the number of preceding passages and the orders in~\eqref{eq:three-mark-list}, including two extra orders per passage and two for differentiation. More precisely, choose $M$ so that $\lceil N^M\rceil\geq\lceil B_i\rceil+2i+6$ for each such rank. Such a fixed $M$ exists by the logarithmic count and position bounds. Choose $J>3M+3$, then $A$ so that $A/6>J+2$ and $2\delta A>J+2$, with $\delta$ as in~\autoref{cor:three-actual-string}. Put $P_0=N^A$. Thus even $N^J+O(1)$ is $o(P_0^{2\delta})$ and $N^{3M+1}=o(N^J)$. These choices concern only the starting point of the comparison. At each contributing center take the first rank $h$ with $D_h\geq P_0$. By the passage bound~\eqref{eq:passage-size-ridge}, $\rho^2\asymp 2+t$ and the duration estimate at the preceding bounce, one has
\bel{eq:three-mark-regular-input}
 P_0\leq D_h\lesssim_L P_0(\log P_0)^{3\beta}\ll D .
\ee
Indeed the previous entrance is before $P_0$, its exit time is comparable, and the square of the volume exponent bounds the time up to the next entrance. For $h=1$ the same passage bound starting at the fixed initial time rules out $D_h\geq P_0$ for large $N$. Thus the whole prefix through $h$ precedes the first mark.

Partition the initial box into cubes of side $\exp(-(\log N)^B)$ with $B$ fixed sufficiently large. For each cube and each realized rank $h$ choose one such center. Its prefix through $h$ continues over the cube at the weaker levels. To see this, follow the segment to any other point, keeping the rank even if its entrance time crosses the auxiliary threshold $P_0$. At the chosen point the continuous weaker gaps exceed $c_L/(1+\log P_0)$ and $2-H_j>1$ through rank $h$. By Step~{\bf 1} of~\autoref{lem:three-mark-extension} and Step~{\bf 2} of~\autoref{lem:lamantin-spatial-cutoff}, the local Lipschitz constants of these gaps, the cuts and the earlier marks are at most $\exp(C_L(1+\log P_0)^C)$ while the times stay comparable. The same proof applies in each coordinate direction. With $B>C+1$ their changes are smaller than half the margins. Finite continuation, separation and transversality exclude a first endpoint of this extension. Uniqueness on overlaps identifies the prefix at any other contributing center of that rank. We have used only $\exp(o(N))$ cubes and ranks.

\vskip.2cm
\noindent{\bf 2.} \emph{Comparison with rational functions.}
Form, at the chosen center, the coordinate Taylor polynomials of degree $r=\lceil N^J\rceil$ of $\vb,\vS,\vT$ and the coordinate components of the frame at the fixed time $l_h$ of that center. On the cube these polynomials and their derivatives through order $N^M$ approximate the fixed-time derivatives evaluated at each point's own entrance. Indeed along a unit direction $v$ and for any of the fields $Y$ one has
\bel{eq:three-mark-moving-jet}
 \partial_v\bigl((\partial^I Y)(l_h(x),x)\bigr)
 =(\partial_v\partial^I Y)(l_h(x),x)
     +\partial_v l_h\,(\partial_t\partial^I Y)(l_h(x),x).
\ee
Through order $r+1$ the first spatial lists cost at most $\exp(C_L r\log N)$ by the polynomial inverse radius. These orders are below the old cutoff~\eqref{eq:three-frozen-cutoff-range}. The last term is $O(\exp(-cP_0^{1/6}))$ by the free equations as in~\autoref{lem:three-mark-extension}. For each $I$ we iterate the integral identity $r-|I|+1$ times along the segment from the chosen center. Absorbing factors $C^r$ in the bound for the lists gives error at most
\be
 \exp\bigl(C_L r\log N-(r-N^M)(\log N)^B\bigr)
       +\exp(-c'P_0^{1/6})\leq e^{-N^J}.
\ee
This uses only the first derivative of the moving time. The same polynomials serve all later histories on their respective reached subsets.

Apply the dominant updates to the polynomials from $h$ up to but excluding $i$. Check accuracy along the realized sequence, point by point. The raw derivative lists through order $m=\lceil N^M\rceil$ cost $\exp(C_L m N)$ on the provisional intervals. On completed passages the inverse active values cost $C\log D$, so the product rule and the finite geometric series for inversion through order $m$ give Lipschitz constants at most $\exp(C_L m^2 N)$ in a neighborhood of radius $\exp(-C_L m N)$ of each real list. {Apply Step~{\bf 2} of~\autoref{cor:three-actual-string} to each completed passage separately at its own scale $D_j$, including wall $3$. Use only the nonlinear comparison. The cutoff covers the reserved orders and the cost $\exp(C_L m^2N)$ is absorbed by $\exp(-cD_j^{1/6})$ since $D_j\ge P_0/2$ and $m^2N=o(P_0^{1/6})$.} There are at most $m$ steps, and at rank $h+d$ we keep $m-2d$ orders. This covers the full list at the target, including the derivative preceding the sum in~\eqref{eq:three-mark-list}. More precisely, if $K=\exp(C_Lm^2N)$ bounds each local Lipschitz constant, then the error through any $j\leq m$ steps is at most
\bel{eq:three-mark-jet-error}
 K^j\bigl(e^{-N^J}+j e^{-c'P_0^{1/6}}\bigr)\leq e^{-N^J/2}.
\ee
Indeed $\log K^m=O_L(N^{3M+1})$. The right side lies inside the stated neighborhood at every step, justifying the induction. The comparison at comparable times is used on the passage only. On the following free flight integrate the discarded terms directly. There $D_{j+1}/D_j\lesssim_L(\log D_j)^{3\beta}$ by~\eqref{eq:passage-size-ridge} and the preceding duration estimate. Its duration and the derivative cost $\exp(C_L m^2 N)$ are absorbed by decreasing the constant in $e^{-cD_j^{1/6}}$. It does not require the entire sequence from $h$ to $i$ to have comparable times. At the final entrance the active lower bound allows the same inversion before applying the test.

Write $U$ for the velocity product for ranks $h,\ldots,i-1$ and $R$ for the resulting rational function for $C_i$. Through all the positive orders needed in~\eqref{eq:three-mark-list}, the coordinate derivatives of $\log|R|$ differ from the actual fixed-time derivatives of $\log|C_i|$ by at most $e^{-N^2}$. Writing $b_*$ for the early velocity polynomial, we also have
\be
 |\vb(l_i)-Ub_*|+|\partial_x\vb(l_i)-U\partial_x b_*|\leq e^{-N^2}.
\ee
Here the matrix is fixed for the realized sequence. No derivative of the sequence and no exit at $i$ enter this comparison.

\vskip.2cm
\noindent{\bf 3.} \emph{Counting matrices.}
By the two boost bounds in Step~{\bf 2} of~\autoref{lem:projected-wall-velocity}, applied to the two prefixes, the early product and its inverse cost at most a power of $N$, and
\bse
\bel{eq:three-full-degree}
 \|U\|+\|U^{-1}\|\lesssim_L \sqrt D\,N^C,\qquad
 \deg R\lesssim_L\sqrt D\,N^C .
\ee
The second estimate follows from~\autoref{lem:three-total-degree} since substitution costs at most $r$. Fix a unit future timelike vector $O$ inside the chamber. The points $U^{-1}O$ lie within distance $\frac12\log D+O_L(\log N)$ of $O$. The images of a small ball about $O$ inside the triangle have disjoint interiors. Comparing hyperbolic areas as in~\autoref{lem:lamantin-point-packing} gives at most $C_L\sqrt D\,N^C$ matrices. Only three choices of final wall are possible per matrix.

At fixed direction of the early velocity one gains the factor $\sqrt D$. Cover the future projective null cone by finitely many compact subarcs of charts on which a ratio $\theta$ of two linear coordinates of $b_*$ is a regular coordinate, the denominator being comparable in modulus to $|b_*|$. The ratios are bounded and their differentials along the normalized circle are bounded away from zero. Let $K(\theta)$ be the corresponding null vector with $-G(O,K)=1$. By the free constraint at $h$ and the polynomial lower bound for $|b_*|$, the normalized $b_*$ differs from $K(\theta)$ by $O(e^{-N^2})$. The velocity comparison at $i$ gives
\bel{eq:three-fixed-ray}
 |UK(\theta)|\lesssim_L N^C/\sqrt D .
\ee
\ese
Indeed $|\vb(l_i)|\lesssim D^{-1/2}\log^C D$ and $|b_*|^{-1}\lesssim_L N^C$. Put $s_D=\frac12\log D$. The point $(e^{s_D}K+e^{-s_D}(2O-K))/2$ on the ray has hyperbolic distance $O_L(\log N)$ from $U^{-1}O$, by taking the negative scalar product and using~\eqref{eq:three-full-degree} and~\eqref{eq:three-fixed-ray}. At fixed $\theta$ packing gives only $C_L N^C$ matrices.

\vskip.2cm
\noindent{\bf 4.} \emph{The full list.}
Fix $1<\alpha_1<\alpha_2<\alpha$. Restrict $R$ to a line of unit direction $v$. Ignore lines with identically zero numerator or denominator, which have no contributing points for this representation. If $H(u)$ is the sum of $|u-\zeta|^{-1}$ over the complex roots of both polynomials with multiplicities, then for $j\geq1$ one has
\be
 |\partial_v^j\log|R||\leq (j-1)!\,H(u)^j,\qquad
 |\{u:H(u)>D^{\alpha_1}\}|
 \lesssim (\deg R)D^{-\alpha_1}\log D .
\ee
For the length bound integrate $\min(D^{\alpha_1},H)$ on the bounded segment, truncating each summand separately. Each integral costs $O(\log D)$, uniformly in the root. This avoids paying the degree twice.

Use all normalized nonzero integer directions with coordinates of modulus at most $m$. Their number is polynomial in $N$. By polarization these suffice for every symmetric coordinate derivative of order $j\leq m$, since signed sums of $j$ coordinate vectors have this form before normalization. The polarization cost is at most $j^j/j!$. Expanding ordered derivatives of the fixed Gevrey frame costs at most $N^{Cj}$, including the number of components. Thus outside the excluded set the term of order $d$ in~\eqref{eq:three-mark-list} is bounded by $N^C D^{\alpha_1}(N^C D^{\alpha_1-D_0})^d$. Since $D_0>\nu$, this gives $\Lambda_i^+\leq D_i^{\alpha_2}$ for large $N$. Integrating along the lines and summing over the cubes, ranks, directions and matrices bounds the excluded volume by $D^{1-\alpha_1+o(1)}$.

\vskip.2cm
\noindent{\bf 5.} \emph{The projected derivative at wall $1$.}
Fix $1/2<\tau_1<\tau_2<\tau$. At a reached point the rational coordinate $\theta$ of Step~{\bf 3} satisfies
\bse
\bel{eq:three-tangent-angle}
 |\nabla\theta|\gtrsim_L N^{-C},\qquad |X_i\theta|\leq e^{-N^2/2}.
\ee
For the first bound use $G(E_h\vb,E_h\vb)\asymp L^{-2}$ and the differentiated free constraint at $h$. Indeed in the decomposition of $b_*$ into scale and normalized direction the radial part is null and orthogonal to the angular part up to exponentially small errors. The scale and its inverse are polynomially bounded in $N$. For the second bound Step~{\bf 2} of~\autoref{lem:projected-wall-velocity} gives $X_i\vb(l_i)=\kappa_i\vb(l_i)$ to exponential accuracy, with $X_i$ frozen at this point. Applying $U^{-1}$ to the compared lists in Step~{\bf 2} gives the same relation for $b_*$. The ratio defining $\theta$ removes this radial term.

Put $Z=\log|R|$. Wherever $\Gamma_i>D_i^{\tau_2}$, the bounded coordinate components of $X_i$,~\eqref{eq:three-tangent-angle} and $|\nabla Z|\lesssim_L D^C$ imply
\bel{eq:three-tangent-area}
 |\nabla\theta\times\nabla Z|\gtrsim_L N^{-C} D^{\tau_1}.
\ee
\ese
Indeed the normal component of $X_i$ relative to a level of $\theta$ contributes a negligible error to $X_i Z$. Use a coordinate $x_j$ realizing the largest component of the cross product and apply the area formula to $(\theta,x_j,Z)$ on the assigned subset. At fixed $(\theta,x_j,Z)$ there are at most $C_L N^C$ possible matrices per cube and rank by Step~{\bf 3}. For each, the equations for $\theta$ and $R=\pm e^Z$ in the plane of fixed $x_j$ have at most $2\deg(\theta)\deg(R)$ regular preimages by the plane Bézout bound. If both cleared equations share a component, at any point of that component their gradients are multiples of its gradient. Such points have zero Jacobian and do not enter the count. The first degree is at most $r$ and the second satisfies~\eqref{eq:three-full-degree}. The range of $Z$ is contained in $[-C_L N,C_L N]$ by the active margins and the polynomial upper bound. The volume charged to this case is therefore at most $D^{1/2-\tau_1+o(1)}$, including all cubes and ranks. No regularity of the boundaries of the reached sets is used.

\vskip.2cm
\noindent{\bf 6.} \emph{The moment.}
Outside the two excluded sets, $\Lambda_i^+\leq D_i^{\alpha_2}$ and $\Gamma_i\leq D_i^{\tau_2}$ at every reached entrance in the group. By the strict gaps in the exponents we have $\mathcal X_N^*\leq e^{-cN}$, and everywhere it is at most $C_L N^C$ by the provisional bounds through the first failing entrance. Sum the two exponentially small volumes over $N\leq k<2N$ and integrate in the original law. The auxiliary centers chosen within cubes enter only the uniform bound for each fixed datum. This proves~\eqref{eq:three-mark-recent} by the moment inequality~\eqref{eq:three-mark-moment} and the finite-stage lower bound.
\end{proof}

\paragraph{Exceptional returns to wall \texorpdfstring{$2$}{2} with a small preceding sum.}

The same count applies to the shear at wall $2$, although the projected derivative in~\eqref{eq:three-mark-directions} is tested only at wall $1$. This distinction is useful at a first small exit. The two visits to wall $2$ separated by wall $3$ need not be treated as independent, and the length of the preceding alternation is unrestricted.

\begin{corollary}[Volume lost at returns with an insufficient earlier sum]\label{cor:three-mark-return}
Use the stopped law of~\autoref{prop:three-mark-recent} and keep $C_N,f_N$ from~\eqref{eq:three-stopped-relative}. Let $C_N^{\rm ret}$ consist of the completed returns $a,j,c$ to walls $2,3,2$ in $C_N$ covered by~\autoref{cor:lamantin-covered-return}. Thus we count only the intersection with the set $\mathcal E_N$ of~\autoref{prop:lamantin-fiber-level}, with the stated trace and transfer estimates uniform in $N$. Then
\bel{eq:three-mark-return}
 \frac{\mu(C_N^{\rm ret})}{f_N}\lesssim_L 2^{-N/2+o(N)} .
\ee
In particular these returns give a summable contribution to~\eqref{eq:three-stopped-series}.
\end{corollary}
\begin{proof}
\noindent{\bf 1.} \emph{The two incoming derivatives.}
Through entrance $a$ the weaker derivative test gives the bound on~\eqref{eq:observed-speed-profile} used in~\autoref{cor:lamantin-covered-return}, by Step~{\bf 1} of~\autoref{prop:three-mark-continuation}. Apply~\eqref{eq:lamantin-covered-return} with $G_i=\log|C_2(l_i)|$ and $F_i=\ve_2(l_i)$. The almost everywhere estimate in the endpoint coordinate applies to spatial volume by the two-sided Lipschitz bound on each vertical segment and Fubini's theorem. No identification of the two sets of stopped histories outside their intersection is needed. Since $|S_a+S_c|\asymp |S_a|+|S_c|$ by $S_a/S_c=1+O_L(e^{-c_8N})$, and $R_N\gtrsim_L1$, at one of $i=a,c$ we have $|F_iG_i|\gtrsim_L d_c^2 N^{-p}$ for a fixed $p$. Here $d_c=\rho(l_c)$ and $d_c^2\asymp_L D_c$. The two time scales are comparable up to powers of $N$, so $k_i\geq N-O_L(\log N)$ and $k_i<2N$.

This is where the two traces matter. At either completed passage the estimate for $E_i=\ve_3(l_i)$ in~\eqref{eq:three-two-traces} and the speed margin~\eqref{eq:three-log-speed} give $|E_i G_i|\lesssim_L D_i^{1/2}N^p$, increasing $p$ if needed. Since $\lambda_i^{\rm ang}$ is bounded, the same entrance therefore satisfies
\bel{eq:three-mark-return-gradient}
 |X_iG_i|=|(F_i-\lambda_i^{\rm ang}E_i)G_i|\gtrsim_L D_i N^{-p}
\ee
with a possibly larger $p$. All these derivatives are evaluated at fixed time. The use of both traces is restricted to the completed returns in this corollary.

\vskip.2cm
\noindent{\bf 2.} \emph{Volume at the indicated scale.}
Put $D=2^{k_i}$. Steps~{\bf 1}--{\bf 3} of~\autoref{prop:three-mark-recent} apply also to $k_i$ just below $N$, since $k_i\asymp N$ and the prefix through that entrance is reached before either mark. Step~{\bf 5} uses only the bounded projection and the relation $X_i\vb(l_i)=\kappa_i\vb(l_i)$ up to rapidly decreasing errors. Both hold at wall $2$ by~\autoref{lem:projected-wall-velocity}. Thus for $Z=\log|R|$ the comparison with~\eqref{eq:three-mark-return-gradient} gives $|\nabla\theta\times\nabla Z|\gtrsim_L D N^{-p'}$ for a fixed $p'$. At fixed $\theta$ the matrix count is polynomial in $N$. Indeed $|X_i\theta|\leq e^{-N^2/2}$, $|\nabla\theta|\gtrsim_L N^{-C}$ and $|\nabla Z|\lesssim_L D^C$, so removing the component of $X_i$ normal to the level of $\theta$ costs $o_L(1)$. The product of the two degrees in the area estimate is at most $C_L\sqrt D\,N^C$. Including the range of $Z$ and all cubes and ranks, the excluded volume at this scale is at most $D^{-1/2+o(1)}$. We take the union over the two possible entrances, without counting pairs. Summation over $N-O_L(\log N)\leq k_i<2N$ and the polynomial lower bound for $f_N$ give~\eqref{eq:three-mark-return}.
\end{proof}

\subsection{Spatial derivatives on successive scales and the total change at wall 3}
The argument on a single scale counts all velocity matrices since a common early entrance. To control derivatives in every direction we instead approximate the fields again at intermediate entrances. Only a short part of the reflection sequence then contributes to the degree at each step.

\paragraph{Recovering the velocity scale in every spatial direction.}
We can dispense with the two trace bounds in the preceding application at the cost of a weaker decay rate for the excluded volume. We approximate the transfers again on shorter intervals after each increase of the time scale. On each new interval very few products occur, while the degree costs only the growth of the product since the last approximation.
\begin{proposition}[Spatial derivatives on successive time scales]\label{prop:three-mark-restart}
Use the stopped comparisons of~\autoref{prop:three-mark-recent}. For every $\epsilon>0$ there is $\delta>0$ such that, except on a set of $\mu$-measure $O_{L,\epsilon}(D^{-\delta})$, at every reached entrance $i$ with $D\leq D_i<2D$, $D$ dyadic and sufficiently large,
\bse
\bel{eq:three-restart-source}
 \Lambda_i^++\sum_{h<i}|u_h|\,|\partial_x\chi_h|
 \leq D_i^{1/2+\epsilon},
\ee
\bel{eq:three-restart-fields}
 \max_{h\le i}\bigl(|\vS(l_h)|+|\vT(l_h)|+
           |\partial_x f_h|\bigr)\leq D_i^\epsilon,\qquad f_h=-u_h/C_h .
\ee
\ese
Here $\partial_x$ denotes coordinate differentiation at fixed time, and $\chi_h$ is given by~\eqref{eq:three-source-terms}. The estimates include the last entrance even if no exit is observed.
\end{proposition}
\begin{proof}
\noindent{\bf 1.} \emph{The scales and the products.}
Write $k=\log_2 D$. Fix a small $\eta>0$. We first estimate the coordinate derivatives of the fields $Y$ used in~\autoref{lem:three-total-degree}. Choose an integer $m$ large and then $\omega>0$ small, with
\bel{eq:three-restart-exponents}
 \zeta=\frac1{2m},\qquad b_j=(j+1)\zeta+2j\omega,\quad
 1\le j\le m,\qquad b_m<\tfrac12+\eta .
\ee
For each realized entrance $i$ take $h_0=h$ as in Step~{\bf 1} of~\autoref{prop:three-mark-recent}, with $P_0=k^A$ and $A$ sufficiently large. Let $h_j$ be the first rank with $D_{h_j}\ge D^{j/m}$ for $0<j<m$, and set $h_m=i$. Consecutive entrance scales have ratio at most $C_L k^C$ by the velocity reflection and~\eqref{eq:three-log-speed}, since the velocity norm at rank $h$ is at most $C_L k^C D_h^{-1/2}$. Thus $D_{h_j}=D^{j/m+o(1)}$ and the ranks are strictly increasing for large $D$.

Let $\Pi_j$ be the velocity product from $h_0$ up to but excluding $h_j$, with $\Pi_0$ the identity. By~\eqref{eq:rolling-whole-transport} on each interval separately,
\bel{eq:three-restart-products}
 \|\Pi_j\|\le D^{j\zeta+o(1)},\qquad
 \|\Pi_j\Pi_{j-1}^{-1}\|\le D^{\zeta+o(1)} .
\ee
Indeed the adapted norms cost at most powers of $k$ at both ends by the ridge bound. The sum of the distances at the minima is bounded as in Step~{\bf 1} of~\autoref{prop:lamantin-chamber} below, leaving the ratio of the two radii $\rho$.

Fix the datum and a coordinate line. Use nested dyadic intervals, initially of length comparable to $D^{-\omega}$. Each initial interval and rank $h_0$ admit the common prefix of~\autoref{prop:three-mark-recent}, since $D^{-\omega}$ is smaller than the cube size used there. On a subinterval of length at most $C D^{-w}$ the number of possible $\Pi_j$ is at most
\bel{eq:three-restart-sector}
 D^{\max(j\zeta-w,0)+o(1)} .
\ee
In fact the normalized null direction at $h_0$ ranges over an arc of length $D^{-w+o(1)}$ by~\eqref{eq:three-mark-moving-jet} and the polynomial bounds there. At each realization put $\Pi_j^{-1}O=O\cosh s+V\sinh s$ and write $O+V_0$ for this null direction, with $V,V_0$ unit in $O^\perp$. As in~\eqref{eq:three-fixed-ray},
\be
 e^{-s}+\bigl(1-G(V,V_0)\bigr)\sinh s
 =-G(O,\Pi_j(O+V_0))\le D^{-j\zeta+o(1)}.
\ee
Thus $s=(j\zeta+o(1))\log D$ by~\eqref{eq:three-restart-products}, and the angle between the unit vectors is at most $D^{-j\zeta+o(1)}$. Disjoint disks of fixed small radius about $\Pi_j^{-1}O$ increase the angular width by at most this order. Integrating $\sinh s$ over the resulting sector proves~\eqref{eq:three-restart-sector}.

\vskip.2cm
\noindent{\bf 2.} \emph{Replacing rational functions by polynomials.}
At stage $j$ group centers in each current interval by the ranks through $h_j$, the final rank, and the products $\Pi_1,\ldots,\Pi_j$. There are at most $k^C$ rank lists since $m$ is fixed. Start with the common Taylor polynomial in Step~{\bf 2} of~\autoref{prop:three-mark-recent}. Given the polynomial from the preceding stage, the rational functions at $h_j$ are the same throughout a class by~\autoref{lem:three-total-degree}. For the comparison at each center use its own realized sequence. At that center the successive divisions are legitimate by the active margins. This also applies to the reduced fractions restricted to the line.

Keep all coordinate derivatives up to a fixed power of $k$, specified below. There are polynomially many since the coordinate derivatives commute. The total degree of their numerators and denominators on the line is at most $D^{\zeta+o(1)}$ by~\eqref{eq:three-mark-degree} and~\eqref{eq:three-restart-products}. Omit zero functions. Apply Step~{\bf 4} of~\autoref{prop:three-mark-recent} to the combined list of roots. Removing length at most $D^{\zeta-b_j+o(1)}$ per class ensures that the sum of the inverse distances to all roots is at most $H=D^{b_j}$. Each remaining fraction $V$ then satisfies at a retained point $y$ on the line
\bel{eq:three-restart-disk}
 |V'(y)|\le H|V(y)|,\qquad
 \sup_{|z-y|\leq 1/(4H)}|V(z)|\le e|V(y)|.
\ee
Indeed the logarithms of the moduli of the ratios of the linear factors are bounded in sum by $2H|z-y|$.

For $j<m$ refine to intervals of length comparable to $D^{-b_j-\omega}$. In each such interval and preceding class with a retained realization, choose one retained point $y$. For each transverse multi-index $\gamma$ let $V_\gamma$ be the corresponding transverse derivative of a component on the line. In transverse coordinates $z'$ vanishing there and line coordinate $z$, restart with the polynomial
\bel{eq:three-restart-poly}
 \sum_{|\gamma|\le q}\frac{(z')^\gamma}{\gamma!}
       \sum_{r=0}^{p}\frac{V_\gamma^{(r)}(y)}{r!}(z-y)^r .
\ee
Thus longitudinal differentiation gives the next derivative of the same model. Through order $q$ the Taylor error is at most
$\exp(k^C)(4H)^q\sum_{r>p}r^q(C D^{-\omega})^{r-q}$
by~\eqref{eq:three-restart-disk} and the bounds on the list at the chosen point. The estimate holds on the refined interval, whether or not its other centers realize that class. Only the rational functions are extended in this step.

Choose the orders and accuracies backwards. For any prescribed final order $k^{H_0}$ and error $e^{-k^{A_0}}$, reserve one more order and use error $e^{-k^{A_0+2}}$ at the last comparison. For each block reserve two further derivatives per passage at its start. The ranks are bounded by a fixed power of $k$ and there are only $m$ blocks. For the resulting largest reserved order $k^M$ choose $J>3M+3$, increasing it also to meet the accuracy requirements below. Require $2\delta A>J+2$ and $A/6>J+2$ for the comparison at $k^A$. The accumulated Lipschitz cost of a block is at most $\exp(k^{C'})$ by Step~{\bf 2} of~\autoref{prop:three-mark-recent}, with $C'$ depending on the reserved orders. Increase the exponent of the required accuracy at the start beyond $C'$ and the output exponent, allocating half the tolerance to each comparison. A polynomial power of $k$ for $p$ suffices for the Taylor error above. The transfer costs depend on the real derivative lists and their accuracies, independently of $p$. There are only $m$ stages. We may therefore take the initial $J,A$ in that proof large enough for all requirements, including the discarded forces at $h_0$. The reserved orders remain below the old cutoff.

\vskip.2cm
\noindent{\bf 3.} \emph{Total length removed.}
The first stage has at most $D^{\omega+\zeta+o(1)}$ classes including intervals. Before stage $j\geq2$ the interval exponent is $w=b_{j-1}+\omega>j\zeta$. By~\eqref{eq:three-restart-sector} applied from the same $h_0$ to each earlier rank and to $h_j$, there are only $D^{o(1)}$ product lists per interval. Its ancestors are unique. Hence the length removed at stage $j$ is at most $D^{w+\zeta-b_j+o(1)}=D^{-\omega+o(1)}$, also at the first stage with $w=\omega+\zeta$. At the last stage~\eqref{eq:three-restart-disk} gives, for each scalar component and each coordinate direction $r$,
\bel{eq:three-restart-jets}
 |\partial_r\partial^\gamma Y(l_i)|\le D^{b_m}|\partial^\gamma Y(l_i)|+e^{-k^{A_0}},
 \qquad |\gamma|\le k^{H_0}.
\ee
The exceptional set defined by failure of this real inequality is measurable independently of the chosen representatives. Integrate the length bound over the two remaining coordinates and the original preparations, then take the union for the three coordinate directions.

\vskip.2cm
\noindent{\bf 4.} \emph{The fields and the differentiated sources.}
Take $A_0>2$ and $H_0$ large enough for two orders beyond~\eqref{eq:three-mark-list}. Iterating~\eqref{eq:three-restart-jets} for the active coefficient gives $|\partial^\gamma C_i|/|C_i|\le 2D^{b_m|\gamma|}$ since $|C_i|^{-1}\lesssim_L k$. Taylor expansion of $\log(1+v)$ with $v$ the relative increment gives $|\partial^\gamma\log|C_i||\le |\gamma|!(C D^{b_m})^{|\gamma|}$ for positive orders. In the fixed Gevrey frame the cost of order $r$ is at most $(r!)^s(C_L D^{b_m})^r$ by the product rule. Thus the series in~\eqref{eq:three-mark-list} is bounded by $C_LD^{b_m}\sum_{d\geq0}(d+1)^s(C_L z_i D^{b_m})^d$.

Choose $6\eta<\epsilon$, with $1/2+\eta<D_0$. Apply the same exclusions on the dyadic scales meeting $[D^\theta,2D]$ for a fixed sufficiently small $\theta>0$. The total cost is $O_L(D^{-\theta\omega/2})$. On earlier scales the provisional polynomial bounds for the fields, $|\partial_x f_h|$ and $|u_h|\,|\partial_x\chi_h|$ cost at most $D^\eta$ in sum, by taking $\theta$ small. The same bound for the fields holds at the first new scale by the consecutive time comparison. On the remaining scales the quotient rule gives
\bel{eq:three-restart-quotient}
 |\partial_x f_h|\leq |C_h|^{-1}
  \bigl(|\partial_x u_h|+|u_h|\,|\partial_x\log|C_h||\bigr)
 \lesssim_L k^C D_h^\eta .
\ee
Here the dual norm argument in~\autoref{prop:three-order-zero} applies in each coordinate direction by the reference frame bounds. Only the incoming value of $C_h$ is inverted. At the first marked entrance the derivative bound follows from the count on that scale, not from having passed the derivative test there. The maximum $M_h$ of one and the absolute shear and torsion components satisfies
\be
 M_{h+1}\leq (1+C|f_h|)M_h+C_L(1+|\partial_x f_h|).
\ee
Indeed the algebraic change in~\eqref{eq:upper-transfer} costs $O(|f_h|)M_h$, and the differentiated terms have bounded frame coefficients. Since $\sum |f_h|\lesssim_L1$ by the count and the speed bound, $M_h\lesssim_L D^{2\eta}$.

By~\eqref{eq:three-restart-jets} the first coordinate derivatives of these fields cost at most $C_L D_h^{1/2+\eta}D^{2\eta}$. At walls $1,2$ differentiation of~\eqref{eq:three-source-terms} therefore costs at most $C_L k^C D_h^{1+2\eta}D^{2\eta}$, including the derivative of the frame in $E\log|C_h|$. At wall $3$ the numerator costs at most $C_L k^C D^{4\eta}$ and its derivative at most $C_L k^C D_h^{1/2+\eta}D^{4\eta}$, using~\eqref{eq:three-restart-jets} also on the first derivative of the velocity. After division by the active coefficient, multiplication by the normal speed at that same wall and summation, the cost is at most $C_L k^C D^{1/2+6\eta}$. This proves both estimates.
\end{proof}

\begin{corollary}[Total change during the observed visits to wall $3$]\label{cor:three-wall-three-tail}
In the setting of~\autoref{prop:three-mark-restart}, fix $0<\epsilon<1/2$. For sufficiently large $B$ there is one exceptional set of measure $O_{L,\epsilon}(B^{-\delta})$, with $\delta>0$, outside which
\bel{eq:three-wall-three-tail}
 \sum_{\substack{A_i=3\\D_i\ge B}}
 \sup_{l_i\le v\le v_i}
 \bigl(|S(v)-S(l_i)|+|T(v)-T(l_i)|
       +|(ST)(v)-(ST)(l_i)|\bigr)
 \lesssim_{L,\epsilon} B^{-1/2+\epsilon}.
\ee
Here $v_i$ is the earlier of the observed endpoint and the exit. Only passages reached before stopping are included. For visits entered with both moduli at least $e^{-\hstop(l_i)}$, the same estimate holds for the absolute changes of $\log|S/T|$ from entry.
\end{corollary}
\begin{proof}
Apply~\autoref{prop:three-mark-restart} with $0<\eta<\epsilon/3$ on every dyadic scale $D\ge B/2$ and take the union of the excluded sets under the original measure. The geometric sum gives the stated exceptional volume. On a retained visit, the incoming values of $W,S,T$ cost at most $C D^\eta$. By the active margin, the monotonicity of $\mathfrak b$ and~\eqref{eq:third-wall-integral} with the inverse active bound $O(\log D)$ in place of a constant,
\bel{eq:three-wall-three-observed}
 \sup_{l_i\le v\le v_i}|I_i(v)|
 \lesssim (\log D)\mathfrak b(l_i)
 \lesssim_L D^{-1/2}(\log D)^C .
\ee
Indeed the consecutive time comparison bounds the logarithmic weight throughout the observed passage. The transfer~\eqref{eq:three-transfer-table} now bounds the shear change by $C_LD^{-1/2+\eta}(\log D)^C$ and the torsion change is rapidly decreasing. Expanding the product costs at most one more factor $D^\eta$. When the two entry margins hold, the changes are less than half the corresponding moduli for large $B$. The logarithmic difference then costs at most a further factor $C\log D$ times the sum of the two absolute changes. The logarithmic count and summation over $D$ prove the claim, uniformly in the observation.
\end{proof}

This controls the contribution of wall $3$ to the logarithmic ratio where both entry margins are available. The absolute product estimate remains valid without those two margins. Its size alone does not permit discarding the middle passage in~\eqref{eq:three-incoming-strip} at a threshold smaller than $D^{-1/2}$.

\subsection{The first derivative loss after changes of reference}
\paragraph{A common estimate after successive changes of reference.}
We now use only the derivative estimate in Steps~{\bf 1}--{\bf 3} of~\autoref{prop:three-mark-restart}. Its proof admits polynomial inverse wall coefficients. The estimates for the individual fields in~\eqref{eq:three-restart-fields} use more and will not be invoked.

\begin{proposition}[First loss of the logarithmic derivative bound after restoration]\label{prop:restored-mark-loss}
Take $n=3$, $\beta>2$ and the logarithmic family of~\autoref{cor:common-start} on the common region with the fixed initial constants and the strict geometric margins of~\autoref{cor:both-diagonal}. Fix $0<\epsilon<1/9$. Measure centers by normalized reference volume on a fixed interior box. At the original cuts allow the restorations of~\autoref{cor:both-diagonal}. Stop when the prescribed geometric or coefficient margins cease to hold, or at the first entrance for which
\bel{eq:restored-mark-limit}
                 \Lambda_i^+>D_i^{1/2+\epsilon}.
\ee
Test the incoming coefficient first. An entrance rejected for lack of this margin is not counted as a derivative failure. For dyadic $D$ let $\mathcal E_D$ consist of the centers for which~\eqref{eq:restored-mark-limit} first holds with $D\le D_i<2D$ on some admissible history of restorations up to that entrance. All earlier tests must be passed. The history is finite and only its feasibility is tested. There is a $\delta>0$ depending on $\epsilon$ such that
\bel{eq:restored-mark-measure}
 \mu(\mathcal E_D)\lesssim_\epsilon D^{-\delta},\qquad
 \mu\Big(\bigcup_D\mathcal E_D\Big)\lesssim_\epsilon(2+t_0)^{-\delta}.
\ee
The bounds are uniform in the prepared datum, $L$ sufficiently large and the number of restorations. They hold also after integrating against any one probability law supported on these prepared data. {The same law on the prepared data and the same reference volume on the initial box are used at every scale. The estimate concerns the absolute volume of first failures, without division by the volume still admitted.}
\end{proposition}
\begin{proof}
\noindent{\bf 1.} \emph{The trace to be counted.}
Use the initial reference for every jet. The exact identity~\eqref{eq:both-diagonal-log} applies also to the last order with its fractional weight. Until the entrance being tested, even the doubled bound $2D_j^{1/2+\epsilon}$ implies~\eqref{eq:observed-speed-profile}, by the estimate after~\eqref{eq:both-diagonal-log}. Thus~\autoref{cor:both-diagonal} supplies the incoming jets on the free trace. It gives a polynomial inverse there before using any derivative test at that entrance. The auxiliary energy is estimated only through this trace. The polynomial bounds remove any need to count the diagonal choices themselves.

{Write $N=\log_2 D$, $D_{\rm in}=2+t_0$ and $P_0=N^A$. Only $2D\ge D_{\rm in}\asymp L^2$ contributes. Fix $0<\eta<\epsilon$, $1/2+\eta<D_0$, and choose $m,\omega$ by~\eqref{eq:three-restart-exponents}. By the logarithmic count and the order bound in~\eqref{eq:three-mark-list}, choose $q=\lceil N^M\rceil$ to cover the tested orders, two extra derivatives per passage and two for the last comparison. Fix $A_0>2$, then $J>\max(3M+4,A_0+1)$ and $A>6(J+3)$ with $2\delta_0 A>J+2$, where $\delta_0$ is the exponent in the comparison on one passage in~\autoref{cor:three-actual-string}. These choices precede the choice of $L$.} Throughout the proof $N^C$ denotes a fixed polynomial independent of $L$. The count, $\rho^2\asymp 2+t$, the logarithmic position bound and~\eqref{eq:three-log-speed} hold with uniform constants. In particular successive entrance scales, including the first relative to $D_{\rm in}$, have ratios at most $CN^C$ by~\eqref{eq:passage-size-ridge}. The incoming velocity norm is at most $CN^C/\sqrt{D_j}$ by the bound on $Y$ and the ridge separation. By~\eqref{eq:rolling-whole-transport}, between scales $B_0\le B$ the product has norm at most $CN^C\sqrt{B/B_0}$. Indeed each minimum has absolute height $O(\log(2+t))$ by the polynomial bounds and the normal energy at the turn. The sum of its distance contributions is bounded by the dyadic sum of $C(1+\log R)^C/R$ in the radial variable $R$.

\vskip.2cm
\noindent{\bf 2.} \emph{An initial polynomial common to a short segment.}
Fix a datum and a coordinate line. Retain the grid of~\eqref{eq:three-restart-exponents} with initial mesh comparable to $D^{-\omega}$. If $P_0\le D_{\rm in}$, start directly on the initial slice. Use one Taylor polynomial per initial interval, of degree $p=\lceil N^J\rceil$ on the initial slice. On that interval the error through order $q$ is bounded by
\be
 C L\exp\big(Cp\log(p+2)\big)(C D^{-\omega})^{p-q}
       +\exp\big(-cD_{\rm in}^{1/6}+Cq^2 N\big).
\ee
The first term follows from~\eqref{eq:unscaled-start}, the second from the free equations up to the first entrance. {The logarithm of the first term is at most $O(N+p\log N)-\omega(p-q)N\log 2$, since $L\lesssim\sqrt D$. In the second term $D_{\rm in}^{1/6}\ge N^{A/6}$. Both errors are therefore $o(e^{-N^J})$ uniformly, including the scale containing the first entrance.}

If $D_{\rm in}<P_0$, take the first entrance $h$ at or above $P_0$. Its scale is at most $CP_0(\log P_0)^C$. For each realized rank $h$ in the initial interval take a witnessing center. On the auxiliary segment retain its absolute diagonals, one for each preceding free cut, with the same ranks and labels. Keep the physical levels of the cuts and the rank $h$ even if the time at that rank crosses the auxiliary threshold. We justify the comparison before constructing the polynomial.

At the witness one can decrease the coefficient margins by a fixed factor and the ridge and compression margins by passing to a fixed weaker value of the margin in~\eqref{eq:rolling-strengthened}. Fix $\vartheta<\vartheta^\prime<\vartheta^{\prime\prime}<1$ from the prescribed margin, uniformly for the witness, the auxiliary cut and the subsequent free flight, respectively. In original components the resulting slack is at least $P_0^{-C}$ by Step~{\bf 1} of~\autoref{cor:both-diagonal}. An original wall alternative is treated by retaining the successful alternative pointwise. Use the doubled bound on $\Lambda_j^+$ only for $j<h$. The height condition has no such slack. On the auxiliary segment only, continue up to height $-1$ instead of zero. Here are the changes in the estimates on that segment.
\begin{itemize}
\item All $W_A$ are at most $e^2$ and $e^{\va^j-\vatot}\leq e^2 e^{-\va^1-\va^2}$, so the strict lateral speed gap persists. Products with an inactive wall retain exponential decay. In the proof of~\autoref{lem:restoration-turn-cost} both estimates using $W_A\le1$ lose at most a fixed factor. In~\eqref{eq:direct-array} the symmetry weights $u_{ij}$ are at most $e^2$ and the bounds on $v_{ij}$ follow from their differential equations. The constants in~\eqref{eq:five-row} may increase by a fixed factor, harmless since $h(t)=o(K_-)$ there.
\item For the two algebraic bounds in~\autoref{prop:strict-compression} apply the chamber inequalities to $\va+V_*$, where $w_A\cdot V_*=1$ for every $A$. On returning to $\va$ the errors in $\rho^2$ and $Y$ are $O(\vatot)$ and $O(\vbtot)$, absorbed by the respective lower bounds of order $\vatot\fsub(\vatot)$ and $\vbtot\fsub(\vatot)$. In the estimate on $\del_t\log Y$ the small heights have modulus at most $1+(2q+6)\log t$ with $q$ the polynomial growth exponent there. The separation estimates away from the active passage retain their strict fractions of $\hsub$ up to bounded errors. The transport bound uses absolute distances. These comparisons do not translate any cut.
\end{itemize}

Along the segment the local Lipschitz bounds for the old cuts, the gaps and the earlier tests are at most $\exp(C(1+\log P_0)^C)$ while the weaker inequalities hold. Indeed the crossing speeds have polynomial inverses by~\eqref{eq:three-log-speed} and the reflection estimate at the completed exits. The moving traces use~\eqref{eq:three-mark-moving-jet} and only $(1+\log P_0)^C$ orders with polynomial inverse radii at their respective times. The weight $\psi$ is Lipschitz even at a change of truncation. For the gaps on the balls use the same unit ball in exponential coordinates and the polynomial first derivatives there. No derivative acts on a diagonal. The regular balls and the common initial region have been fixed before this comparison. The variation $D^{-\omega+o(1)}$ is smaller than the available slack. {Parametrize the segment from its witness by arclength. Work on the connected interval on which the same cuts through entrance $h$ exist and the weakened tests hold. The preceding bounds apply also to the minimum or maximum of the gaps on a ball or a time interval, by identifying balls with the same unit ball and time intervals by affine maps. For a disjunction take the maximum of the two margins before taking the spatial infimum. The variation of each gap over this interval is bounded by
\be
 C D^{-\omega}\exp\big(C(1+\log P_0)^C\big)=o(P_0^{-p_*})
\ee
for every fixed $p_*$. Thus none of the weakened tests can reach equality. The number of ranks is fixed on this interval. At a putative endpoint the Lipschitz bounds give limits of all cut times. Consecutive cuts cannot coalesce by the separation of the two levels, the ridge bound and bounded time derivatives on this finite interval.

We justify existence on a neighborhood of the limiting balls. Fix $L$ and the finite time horizon for this argument only. The estimates through each reached entrance give a common finite Sobolev bound at an order above $3/2+3$ and a positive lower bound for the energy radius. By the construction in Step~{\bf 3} of~\autoref{prop:restart-finite} the local lifetime and the bounds on the first derivatives of the metric in the restarted coordinates are uniform on this family. Write $\lambda>0$ for a common lower bound on the gap between the inward speed of the prescribed balls and the causal speed in the reference metric. It exists on this compact interval by the strict speed comparison above. The centers here are fixed spatial points. Choose a common time step $\Delta>0$ below the local lifetime. By uniform continuity of the prescribed speed and the uniform metric bounds, reduce $\Delta$ so that throughout the restarted neighborhood the speed comparison at the boundary retains gap $\lambda/2$. This uses the uniform extension collars in that construction and only points within $O(\Delta)$ of the starting boundary.

For an observation at $v\ge t_0+\Delta$ restart on the ball at $v-\Delta$. The backward causal cone from the ball of radius $r(v)+\lambda\Delta/4$ at $v$ meets the starting slice strictly inside the given ball. Indeed along a backward ray near the boundary the excess of its distance from the center over the prescribed radius decreases at rate at least $\lambda/2$ in backward time. Rays farther inside cannot reach the starting boundary by the uniform upper speed bound. Thus the enlarged ball lies in the domain determined by the unextended data. For earlier observations use the common initial neighborhood, decreasing $\Delta$ if needed. The strict inclusion persists for a short time beyond the last observation. These widths may depend on $L,P_0$ and never enter the counting estimate.

A center sufficiently close to the putative endpoint therefore supplies its development through the limiting entrance on a neighborhood of the limiting balls. The restarts agree there by uniqueness on the common domains of dependence. The same holds for any other realized history on the segment. The limiting crossings are transverse. An extra first contact on a free interval would itself satisfy~\eqref{eq:uniform-entry} and hence persist at nearby centers. At a first exit the potential is exponentially small, so the positive outgoing speed is comparable to the incoming speed by the normal energy identity and dominates the derivative of the exit level by~\eqref{eq:three-log-speed} and~\eqref{eq:common-switching}. A competing wall is excluded by separation. Thus the ranks persist by the implicit function theorem. Together with the strict residual margins this continues the interval unless the segment is exhausted. No test on $\Lambda_h^+$ enters this argument.}

{At rank $h$ use the Taylor construction of~\eqref{eq:three-mark-moving-jet} with degree $p=\lceil N^J\rceil$. Throughout the segment the scale is comparable to the witness scale by the preceding Lipschitz bound. The old cutoff dominates $p+1$ by~\eqref{eq:three-frozen-cutoff-range}. The polynomial amplitudes of~\autoref{cor:both-diagonal}, the polynomial inverse radius and the fixed Gevrey coordinate frame bound each spatial list through $p+1$ by $\exp(Cp\log N)$. Indeed the logarithms of the amplitudes and inverse radii are $O(\log N)$ and $\log((p+1)!)=O(p\log N)$. At this free trace the time derivative in~\eqref{eq:three-mark-moving-jet} retains the discarded exponential. Iteration along the line, with no second differentiation of the entrance time, bounds the error by
\be
 \exp(Cp\log N)\bigl((C D^{-\omega})^{p-q}
                  +\exp(-cN^{A/6})\bigr)=o(e^{-N^J}).
\ee
This estimate uses no constant from the comparison at fixed $L$.}

\vskip.2cm
\noindent{\bf 3.} \emph{Counting products from either starting scale.}
Denote the starting scale by $B_0$, equal to $D_{\rm in}$ or to the scale of $h$. In the second case these scales lie between $P_0$ and $P_0(\log P_0)^C$ up to constants. Normalize the starting velocity by $-G(O,\vb)$, with $O$ a fixed interior unit timelike vector, and replace its spatial part in $O^\perp$ by the unit vector in the same direction. Denote the resulting null vector by $n_0$. On a cell of length $O(D^{-w})$ in the initial interval its directions range over an arc of length at most
\be
 C N^C\sqrt{B_0}\,D^{-w}.
\ee
Indeed $|\vb|^{-1}\lesssim N^C\sqrt{B_0}$ and at $t_0$ the first derivatives are uniformly bounded. At $h$ use the polynomial bounds of Step~{\bf 2}. The change to a null vector costs $O(\exp(-c B_0^{1/6}))$ by the free constraint. This error remains negligible after all the velocity products by the choice of $A$.

For a realized product $\Pi$ from this start to a rank of scale $B$, up to factors $N^C$ in that scale, one has
\bel{eq:restored-sector}
 \|\Pi\|\lesssim N^C\sqrt{B/B_0},\qquad
 | \Pi n_0|\lesssim N^C\sqrt{B_0/B},\qquad
 \#\{\Pi\}\lesssim N^C(1+\sqrt B\,D^{-w}).
\ee
The second bound uses the actual reflected velocity and the accumulated rapidly decreasing defects. For the last bound apply the disk argument of~\eqref{eq:three-restart-sector}. At distance $s\ge1$ the first two bounds give $e^s$ comparable to $\sqrt{B/B_0}$ up to powers of $N$, with angular enlargement at most $CN^C\sqrt{B_0/B}$. Multiplying the enlarged arc length by the upper bound for $e^s$ proves the count. Bounded distances give only a bounded number of matrices. In particular the factor from normalizing a small initial velocity cancels even on the first scales.

Use the same levels $D^{j/m}$ as in~\autoref{prop:three-mark-restart}, ending at the target rank. For levels at or below $D_{\rm in}$ retain the initial slice with the identity product. If an intermediate level has no separate entrance, repeat the corresponding rank. Consecutive block products still have norm at most $N^C D^\zeta$, by the scale ratio bound in Step~{\bf 1}. An empty block has the identity product and requires no exclusion. Retain the grid refinement even on these levels. One may simply restrict the initial polynomial to each finer cell until the first nonempty block.

\vskip.2cm
\noindent{\bf 4.} \emph{The first failing entrance.}
For each target use the very same rational transfers in the original coordinates by~\eqref{eq:diag-impulse-common}. At all the divisions, including the final logarithm, the inverse costs at most $D^C$. For jets through order $q$ the reciprocal series on a neighborhood of radius $\exp(-CqN)$ thus costs at most $\exp(C' q^2 N)$ in the Lipschitz estimate. Apply the nonlinear estimate in Step~{\bf 2} of~\autoref{cor:three-actual-string} to each completed passage at its own scale and integrate the discarded terms on the subsequent free flight as in Step~{\bf 2} of~\autoref{prop:three-mark-recent}. The error at each transfer retains $\exp(-cP_0^{1/6})$ before estimating the derivatives. {There are at most $q$ transfers. The full amplification $\exp(Cq^3N)$ takes an error $e^{-N^J}$ to $o(e^{-N^{A_0}})$ and leaves it inside every inversion neighborhood. At each of the finitely many restarts the Taylor remainder from~\eqref{eq:three-restart-disk} costs at most $\exp(Cq^2N+Cq\log p-c(p-q)N)$, again $o(e^{-N^J})$. The bound on the real lists follows from the reference radius and amplitudes at the realization and then by induction for the approximating lists.} The old cutoff dominates all reserved orders at scales above $P_0$ by~\eqref{eq:three-frozen-cutoff-range}. At $t_0$ the full initial norm is available.

The degree bound~\eqref{eq:three-mark-degree} and~\eqref{eq:restored-sector} give the same total length $D^{-\omega+o(1)}$ removed on each line as in Step~{\bf 3} of~\autoref{prop:three-mark-restart}. In detail, the first grid costs at most $D^{\omega+\zeta+o(1)}$ classes and each subsequent grid at most $D^{b_{j-1}+\omega+o(1)}$, since $b_{j-1}+\omega>j\zeta$. Multiply each by $D^{\zeta-b_j+o(1)}$ and use~\eqref{eq:three-restart-exponents}. These counts include the ranks but no choices of references. The errors and the bounds here are uniform in $L$.

Apply~\eqref{eq:three-restart-jets} to $C_i$ through two orders beyond the list, with this choice of $A_0$. With $H=D^{b_m}$, iteration gives
\be
 \frac{|\partial^\gamma C_i|}{|C_i|}
 \le H^{|\gamma|}\big(1+|\gamma|D^C e^{-N^{A_0}}\big)
 \le 2H^{|\gamma|}.
\ee
As in Step~{\bf 4} of that proof the fixed Gevrey frame gives
\be
 \Lambda_i^+\le C H\sum_{d\ge0}(d+1)^s(Cz_iH)^d
             \le C' H < D_i^{1/2+\epsilon}.
\ee
Only the numerical series has been extended. Thus the first failure requires a removed point. {For each coordinate direction take the set of actual first failures for which at least one of the corresponding inequalities~\eqref{eq:three-restart-jets} fails. These three sets cover $\mathcal E_D$ by the preceding calculation. On each line the corresponding set lies in the removed intervals, regardless of the representatives used to construct them. At stage one the length exponent is $\omega+2\zeta-b_1=-\omega$ and at subsequent stages it is $b_{j-1}+\omega+\zeta-b_j=-\omega$. All rank and degree factors outside these powers are bounded by powers of $N$ since the number of stages is fixed. The line estimate is thus uniform for every fixed $\delta<\omega$.

The sets just defined use physical traces only. A common diagonal on a ball exists precisely when~\eqref{eq:restoration-g-range} is nonempty with positive infima. These infima are continuous on a regular branch by parametrizing the balls by the same compact unit ball. The absolute factors at separate cuts can be eliminated separately since the physical traces and the test in the initial reference are unchanged. At each finite rank, continuous dependence on the initial datum on a finite regular interval and transversality give locally continuous traces, including the derivatives in the finite list. For tests over a time interval take extrema after rescaling to a fixed compact interval. A countable cover in the finite-order Sobolev topology for each list and a countable union over ranks give joint measurability. No Taylor representative enters these tests.

The reference density is bounded on the fixed box. Fubini's theorem in the three directions gives the first bound of~\eqref{eq:restored-mark-measure}. For any one law $\nu_L$ on the prepared data $U_0$, Tonelli's theorem gives
\bel{eq:restored-mark-law}
 \int \mu\Bigl(\bigcup_D\mathcal E_D(U_0)\Bigr)\,d\nu_L(U_0)
 \le C_\delta\sum_{2D\ge D_{\rm in}}D^{-\delta}
 \lesssim_\delta D_{\rm in}^{-\delta}.
\ee
Here $D$ runs over dyadic scales. When starting from a projected law one may restrict it to the preparation event once at the initial time. No independence of the entrance tests is required.}
\end{proof}
\phantomsection\label{rates:use:23353}

In particular, for the choices of $g$ in~\eqref{eq:restoration-backward-size}, the sharper frame and torsion bounds following~\eqref{eq:both-diagonal-log} hold outside a set of vanishing initial measure up to the first geometric or coefficient failure. The absolute bound~\eqref{eq:restored-mark-measure} does not give a lower bound for the measure of the centers for which those failures never occur.

{
\paragraph{Approximation in the initial product.}
We apply the degree calculation to the length estimate in Section~\ref{sec:three-rational}. The distinction between spatial derivatives and derivatives in the initial parameter matters here.
If the incoming jet list on a common word is polynomial in $u$ of degree at most $p$, substitution in~\autoref{lem:three-total-degree} gives degree at most $Cp(d+1)(1+\|U\|)$ through spatial order $d$. The same substitution works with a common polynomial denominator of degree at most $p$ by homogenization. Fixed products and one division in~\eqref{eq:one-angle-zero} cost a constant factor when all additional inputs have the same representation. This calculation concerns the dominant model. The approximation error must still be estimated on the realized inputs. In particular the spatial Taylor polynomials of~\autoref{prop:restored-mark-loss} do not parametrize the projected data by $u$. Its exceptional volume can be discarded once in the initial measure, before disintegration, whenever that measure is the one in~\eqref{eq:restored-mark-law}. It cannot be discarded with the same bound on each conditional line.

}

\paragraph{The return through wall $3$ without separate bounds at the two ends of each bounce.}
We return to the original margins of~\autoref{prop:three-mark-restart} and its individual bounds~\eqref{eq:three-restart-fields} for the derivative of the change of shear at the middle wall. In particular we need neither a lower bound on the outgoing torsion nor an estimate on a future flight. We now allow every size of the incoming shear.

\begin{corollary}[The earlier signed sum and the outgoing product]\label{cor:three-mark-wide}
Use~\autoref{prop:three-mark-restart} at reached returns $a,j,c$ with successive walls $2,3,2$ and $N\leq k_c<2N$. For any $\epsilon>0$, outside a set of $\mu$-measure $O_L(e^{-c_\epsilon N})$ for some $c_\epsilon>0$, one has
\bel{eq:three-mark-middle}
 |e_{ac}|+v_c|\chi_c-\chi_a|+v_c|\psi_c-\psi_a|
 \leq D_c^{-1/2+\epsilon},
\ee
where $v_i=-u_i$, $\psi_i=E_i\log|S(l_i)|$ and $e_{ac}$ is defined in~\eqref{eq:lamantin-point-weights}. This includes an unfinished passage at $c$.

At a completed first small exit on $G$, use also the polynomial transfer, constraint, velocity and mass comparisons of~\autoref{prop:lamantin-terminal-weight} and~\autoref{lem:lamantin-terminal-size}, with the weight~\eqref{eq:lamantin-return-parameters}. Use the sums $D_{<a},J_{<a}$ of~\eqref{eq:lamantin-return-sums}, whose weights are calculated through $c$, and the preceding mass in~\eqref{eq:lamantin-one-count}. Then, outside the same exceptional set for $\epsilon<1/2$, there are constants $\kappa,C>0$ such that
\bel{eq:three-mark-wide}
 D_{<a}+C P_+^2\geq\kappa(R_N^2+P_a^2+J_{<a}),\qquad P_+=(ST)(r_c)/2 .
\ee
In particular, for first exits in $C_N$ with $f_N$ as in~\eqref{eq:three-stopped-relative}, within~\eqref{eq:lamantin-fiber-width} for $c_7$ sufficiently small, the returns satisfying~\eqref{eq:lamantin-fiber-deficit} for small enough $\kappa_2$ cost a summable fraction of $f_N$, without~\eqref{eq:three-two-traces}.
\end{corollary}
\begin{proof}
\noindent{\bf 1.} \emph{The change of the logarithmic derivative.}
Write $D=D_c$. The scales at $a,j,c$ agree up to powers of $N$. Apply Steps~{\bf 3} and~{\bf 4} of the proof of~\autoref{prop:three-mark-restart} at all three ranks with an arbitrarily small exponent $\eta>0$. The union over $k$ between $N-O_L(\log N)$ and $2N$ still has exponentially small measure. In the estimates below $\lesssim_{\log}$ permits a fixed power of $N$. All shear and torsion components and $|\partial_x f_h|$ at these ranks cost at most $D^\eta$. By~\eqref{eq:three-restart-jets}, their first spatial derivatives, referring here to shear and torsion, cost at most $C_L D^{1/2+2\eta}$. Also $|\psi_a|\lesssim_{\log}D^{1/2+\eta}$ by the bound on $\Lambda_a^+$.

The transfer at $a$ and the middle shear change give $e_{ac}=-f_j W(l_a)T(l_j)/2$ up to rapid errors. Moreover $S_c-S_a=-f_jW(l_j)$, $E_c-E_a=f_jF_j$ and $E_j=E_a$ to the same accuracy, including one derivative. Therefore
\be
 |S_c|\,|\psi_c-\psi_a|
 \lesssim |f_j|\bigl(|F_j S_c|+|E_j W(l_j)|+|W(l_j)\psi_a|\bigr)
   + |W(l_j)E_j f_j|+O_L(D^{-1}).
\ee
Here each field acts on its indicated fixed-time trace. The right side is $O_{\log}(D^{2\eta})$. The change of $H=\vT^1{}_{13}-\vT^2{}_{23}$ at $a$ is $-2f_a\vT^2{}_{13}$ and at $j$ it is $f_j(\vT^1{}_{12}+\vT^3{}_{23})-F_j f_j$ by~\eqref{Tdom}. Since $\chi_h-\psi_h=H(l_h)-f_h\vT^2{}_{13}(l_h)$ at $h=a,c$, the active margin at $c$ and $|f_j|+v_c\lesssim_{\log}D^{-1/2}$ give~\eqref{eq:three-mark-middle} when $2\eta<\epsilon$.

\vskip.2cm
\noindent{\bf 2.} \emph{Keeping the actual outgoing product.}
Put $x=\vb^1(l_a)$ and $x_h=E_hu_h$. Use the algebraic identity~\eqref{eq:lamantin-return-cut}, which follows from~\eqref{eq:lamantin-terminal-identity} before any restriction on the exit width. Substitute
\be
 (v_a+v_c)\chi_a
 =P_+-P_a-x_a-x_c-e_{ac}-v_c(\chi_c-\chi_a)
\ee
up to a rapidly decreasing error. Write $\vb(l_a)=(x,y,z)$. The two permutations give $v_a=x-y$, $v_j=x-z$ and $v_c=y-z$ to this accuracy. The free constraint gives $z=-xy/(x+y)$, so $\gamma=2x/(v_a+v_c)=2(x+y)/(x+2y)$ lies in $[4/3,2]$ up to rapid errors. Here $x>y>0$ on the null representative by~\eqref{eq:lamantin-return-angle}.

We need only bounded velocity derivatives. By~\eqref{eq:three-numerators}, $|x_a|+|x_j|+|x_c|\lesssim1$. At $j$ the field is still $E_a$ up to rapid errors, so the first two bounds control $E_a(x-y)$ and $E_a(x-z)$. Consequently $E_a\vb=(E_a x)\mathbf1+O(1)$. Since $G(\vb,\mathbf1)=-2\vbtot$ and $|\vb|\lesssim\vbtot$, the differentiated free constraint gives $|E_ax|\lesssim1$ and hence $|B_a|\lesssim1$. No restriction on the exit width enters this estimate. The left side of~\eqref{eq:lamantin-return-cut} is therefore at most
\be
 -(\gamma-1)P_a^2+\gamma P_aP_+ +O_L(1+|P_a|)
 \leq -c_*P_a^2+C P_+^2+O_L(1).
\ee
The positive term $\mathcal D$ on its right is bounded below by a fixed multiple of $R_N^2$ by~\eqref{eq:lamantin-one-count} and~\eqref{eq:lamantin-terminal-size}. This proves~\eqref{eq:three-mark-wide}. At the small exit $|P_+|\lesssim |S_c|/N$ up to rapid errors. Under~\eqref{eq:lamantin-fiber-width} this absorbs the product term. The finite-stage bound~\eqref{eq:lamantin-one-floor} absorbs the polynomial loss in dividing the exceptional volume by $f_N$.
\end{proof}

\subsection{The outgoing product at a return through walls 2, 3 and 2}
For a threshold of size $\qnum(l_c)^{-1-\epsilon}D_c^{-1/2}$ the error in~\eqref{eq:three-mark-middle} is too large. We retain the first correction at the middle wall. Its effect on the direction of differentiation is of the same order as its effect on the shear.

\begin{proposition}[The outgoing product to first order in the middle transfer]\label{prop:three-return-first-correction}
Use the stopped comparisons of~\autoref{prop:three-mark-restart} at consecutive reflected passages $a,j,c$ with labels $2,3,2$. Write $D=D_c$, $P=ST/2$, $v_i=-u_i$, $\psi_a=E_a\log|S_a|$ and denote entry values by subscripts. Put $f_j=-u_j/C_j$ and
\bse
\bel{eq:three-return-first-correction}
 \begin{aligned}
 \mathcal B_{ajc}={}& f_j F_j u_c-\tfrac12 f_jW_jT_j-v_c F_j f_j\\
 &+\frac{v_c}{S_a}
 \bigl(f_j F_j S_j-E_j(f_j W_j)+f_j W_j\psi_a\bigr).
 \end{aligned}
\ee
Here $F_j u_c$ uses the coefficients of $F_j$ on the fixed-time trace at $l_c$. For every $0<\eta<1/2$, outside a set of measure $O_{L,\eta}(e^{-c_\eta N})$ for $N\leq k_c<2N$, at every completed return one has
\bel{eq:three-return-first-prediction}
 \begin{aligned}
 P(r_c)={}&P(l_a)+E_a\bigl((w_2+w_3)\cdot\vb(l_a)\bigr)\\
 &+(v_a+v_c)\chi_a+\mathcal B_{ajc}+O_{L,\eta}(D^{-1+\eta}).
 \end{aligned}
\ee
\ese
All terms on the right are available at the last entrance. No inverse of the outgoing torsion is used.
\end{proposition}
\begin{proof}
\noindent{\bf 1.} \emph{The two velocity changes.}
Use the exclusions in Step~{\bf 1} of~\autoref{cor:three-mark-wide} with an exponent $\lambda>0$ such that $8\lambda<\eta$. The estimates hold simultaneously on the three scales, up to powers of $\log D$, on taking a union under the original law. Suppress rapidly decreasing errors in the transfers through one spatial derivative. If $s_i$ denotes velocity reflection at wall $i$, then $w_2s_3s_2=w_3$. Thus $u_c=w_3\cdot\vb(l_a)$ and $E_c=E_a+f_j F_j$. Adding the two completed changes at wall $2$ and the middle change at wall $3$ gives
\bel{eq:three-return-unexpanded}
 \begin{aligned}
 P(r_c)={}&P(l_a)+E_a\bigl((w_2+w_3)\cdot\vb(l_a)\bigr)
 +(v_a+v_c)\chi_a\\
 &+ f_jF_j u_c-\tfrac12 f_j W_jT_j+v_c(\chi_c-\chi_a).
 \end{aligned}
\ee
All differentiations are at fixed times, with the indicated matrices held fixed.

\smallskip
\noindent{\bf 2.} \emph{The two logarithmic derivatives.}
The identities $S_c=S_j-f_jW_j$, $S_j=S_a$ and $E_j=E_a$ give
\bel{eq:three-return-log-exact}
 \psi_c-\psi_a=
 \frac{f_j F_j S_j-E_j(f_jW_j)+f_j W_j\psi_a-f_j F_j(f_jW_j)}{S_c}.
\ee
Up to powers of $\log D$, the first three terms in the numerator cost $O_L(D^{2\lambda})$ together, since $|f_j|\lesssim_{\log}D^{-1/2}$, $|\partial_x f_j|+|W_j|\lesssim_L D^\lambda$ and the first derivatives of $S_j,W_j$ cost $O_L(D^{1/2+2\lambda})$. The last term costs $O_{\log}(D^{-1/2+2\lambda})$. Both $S_a$ and $S_c$ are active at their respective entrances. Hence the replacement of $1/S_c$ by $1/S_a$ costs $O_{\log}(D^{-1/2+\lambda})$ before multiplication by the numerator. Finally the changes of $H$ computed above and~\eqref{eq:three-source-terms} give
\bel{eq:three-return-log-rest}
 \chi_c-\chi_a=\psi_c-\psi_a-F_j f_j+O_{\log}(D^{-1/2+\lambda}).
\ee
Multiplication by $v_c\lesssim_{\log}D^{-1/2}$ absorbs all discarded terms into $O_{L,\eta}(D^{-1+\eta})$. Substitution proves~\eqref{eq:three-return-first-prediction}.
\end{proof}

By the logarithmic count the remainder is $o_L(\qnum(l_c)^{-1-\epsilon}D^{-1/2})$ as $D\to\infty$ at fixed $L$, for every fixed $\epsilon>0$. This comparison does not bound the probability that the retained expression is small. In particular $\mathcal B_{ajc}$ depends on the same initial data as the velocity derivative.

\paragraph{Accumulated variation and the signed sum before the return.}
The same estimates separate the two terms in~\eqref{eq:lamantin-terminal-remainder} whose absolute summability does not follow from the powers of time. We keep the original measure throughout. Fix $0<\eta<1/4$. For this estimate retain the centers for which, at every reached entrance $h$ of index $k_h\geq N_*$,
\bel{eq:three-mark-two-orders}
 |\partial_x G_h|\le \rho_h^{1+\eta},\qquad
 |\partial_x^2G_h|\le \rho_h^{2+2\eta},\qquad
 G_h=\log|C_h|,\quad \rho_h=\rho(l_h).
\ee
Here $N_*$ is a sufficiently large fixed dyadic index. We test only the past before index $N$ in defining the retained subset $S_N'$ of $S_N$, and write $f_N'=\mu(S_N')$. A first failure is recorded at entrance, before considering the exit.

\begin{lemma}[Reduction to two derivatives in one fixed direction]\label{lem:three-mark-angular}
Under~\autoref{prop:three-mark-restart} and the finite-stage hypotheses of~\eqref{eq:lamantin-one-floor}, one has $f_N'\gtrsim_L(1+N/L)^{-P}$ for $N\geq N_*$. The loss from~\eqref{eq:three-mark-two-orders} in each group, divided by $f_N'$, is summable over the dyadic groups.

Use the transfers and comparisons of~\autoref{prop:lamantin-terminal-weight} on such a retained history through a terminal entrance $m$ passing both derivative tests, with no earlier mark. Let $X$ have the components of $\ve_3(l_m)$ frozen in the reference frame. For $h<m$ at wall $g=1,2$ write $p_h=p_{g,h}(\alpha)$, $r_h^*=p_{3-g,h}(\alpha)$ as in~\eqref{eq:lamantin-terminal-weights} and $B_h^X=X(2\vbtot+\vb^1)(l_h)$. Uniformly for $a\leq m$,
\bel{eq:three-mark-angular}
 \begin{aligned}
 \sum_{h<a}L_h(\alpha)
 &=2\sum_{\substack{h<a\\ A_h=1,2}}\!
 \Bigl(r_h^*u_h X^2G_h+
 \bigl(u_hB_h^X+(2r_h^*-p_h)Xu_h\bigr)XG_h\Bigr)
 +O_{L,N_*}(1).
 \end{aligned}
\ee
The weights include the passages through $m$ even if the sum stops earlier. Wall $3$ still enters the weights, the velocity and the fields.
\end{lemma}
\begin{proof}
\noindent{\bf 1.} \emph{The retained volume.}
On $G_N^0(q)$ the two bounds~\eqref{eq:three-block-jets} imply~\eqref{eq:three-mark-two-orders} through index $N-1$, by converting the two fixed orders to coordinates and increasing $N_*$. Thus the lower bound follows as in the finite-stage argument above. By~\eqref{eq:three-restart-jets} and the logarithm estimate in Step~{\bf 4} of~\autoref{prop:three-mark-restart}, used with a smaller exponent, failures in $[N,2N)$ have total measure $O_L(e^{-cN})$. This absolute estimate absorbs the polynomial inverse of $f_N'$. No continuation of the solution past a mark enters this restriction.

\vskip.2cm
\noindent{\bf 2.} \emph{Derivative bounds on the retained history.}
Write $\preceq$ for an upper bound up to $C_{L,N_*}(1+\log \rho_h)^C$ at rank $h$. The finite initial range is covered by the provisional bounds. We have $|u_h|+|f_h|\preceq \rho_h^{-1}$ and $|\partial_x u_h|\preceq1$. Also $|\partial_x^2 u_h|\preceq \rho_h$ by the inverse transport of the second derivatives and the product bound in Step~{\bf 2} of~\autoref{lem:projected-wall-velocity}. Applying~\eqref{eq:three-mark-two-orders} to $f_h=-u_h/C_h$ gives $|\partial_x f_h|\preceq \rho_h^\eta$ and $|\partial_x^2 f_h|\preceq \rho_h^{1+2\eta}$. Consequently at both free ends of the completed passages
\bel{eq:three-mark-low-fields}
 |\vS|+|\vT|+|\partial_x\ve|\preceq \rho_h^\eta,\qquad
 |\partial_x\vS|+|\partial_x\vT|\preceq \rho_h^{1+2\eta}.
\ee
Indeed the frame updates use $f_h$ alone. The recurrence~\eqref{eq:three-transfer-table} and the change of basis in the bracket give the first bound by summing $1+|\partial_x f_h|$ with bounded product of the factors $1+C|f_h|$. Upon differentiation the same factors multiply the derivatives of shear and torsion. The other terms cost at most a constant times
$1+|\partial_x^2 f_h|+|\partial_x f_h|(1+|\partial_x\ve|+|\vS|+|\vT|+|\partial_x f_h|)$.
The count and free estimates give the second bound.

\vskip.2cm
\noindent{\bf 3.} \emph{The terms at wall $3$.}
At this wall the changes of $C_1,C_2$ are zero and $-f_hW/2$, respectively, up to rapid errors. Hence their sizes are $\preceq \rho_h^{-1+\eta}$ for the changes and $\preceq \rho_h^{2\eta}$ for the changes of their derivatives by~\eqref{eq:three-mark-low-fields}. The field $E$ changes by $f_h F$. In~\eqref{eq:lamantin-corrected-j} this gives
\be
 |\Delta_h K_1|+|\Delta_h K_2|\preceq \rho_h^{3\eta}.
\ee
For instance, the change of the multiplier in $C_{3-g} E C_g$ costs at most $\rho_h^{-1+\eta}\rho_h^{1+2\eta}$ up to logarithms. The algebraic corrections are bounded by $\rho_h^{3\eta}$ at each end. Also $|\chi_h|+|q(l_h)|\preceq \rho_h^{2\eta}$, where $q=ST/2-E(2\vbtot+\vb^1)$. For the product term in~\eqref{eq:lamantin-terminal-third} we use
$|u_h\chi_h q(l_h)|\preceq \rho_h^{-1+4\eta}$.
The other two terms there cost $\preceq \rho_h^{-2+4\eta}+\rho_h^{-1+3\eta}$ since $|p_{a,h}(\alpha)|\preceq \rho_h^{-1}$ by the count and free speed estimates.

\vskip.2cm
\noindent{\bf 4.} \emph{Freezing the direction at the last entrance.}
At the other two walls the tail of the frame updates gives $|E_h-X|\preceq \rho_h^{-1}$ in components at the center. Only the difference of the values is estimated by this tail. The derivative of the moving frame is bounded by~\eqref{eq:three-mark-low-fields}. We obtain
\bse
\be
 |\chi_h-XG_h|\preceq \rho_h^\eta,\qquad
 |E_h\chi_h-X^2G_h|\preceq \rho_h^{1+2\eta}.
\ee
In the second estimate, the difference of the quadratic coefficients costs $\rho_h^{-1}|\partial_x^2G_h|$, and differentiation of the frame costs at most $C(1+|\partial_x\ve|)|\partial_xG_h|$. The derivative of the algebraic part of~\eqref{eq:three-source-terms} satisfies the same bound. For the velocity, $|(E_h^2-X_h^2)u_h|\preceq \rho_h^\eta$, with $X_h$ frozen at $h$ as in~\eqref{eq:lamantin-terminal-remainder}. Replacing $E_h$ by $X$ in $B_h$ and $E_hu_h$ costs $\preceq \rho_h^{-1}$. Since $|p_h|+|r_h^*|\preceq \rho_h^{-1}$ by summing the later speeds, the error in the summand after these replacements satisfies
\be
 \bigl|L_h(\alpha)-2r_h^*u_hX^2G_h
       -2\bigl(u_hB_h^X+(2r_h^*-p_h)Xu_h\bigr)XG_h\bigr|
 \preceq \rho_h^{-1+2\eta}.
\ee
\ese
Indeed $|Eu-u\chi|\preceq \rho_h^\eta$ and $|\Delta_h(zC_1)|\preceq \rho_h^{-1+\eta}$ in the last two terms of~\eqref{eq:lamantin-terminal-remainder}. The bounds at all three walls are absolutely summable by the logarithmic count. This proves~\eqref{eq:three-mark-angular}.
\end{proof}

\paragraph{The contribution of the earlier reflections at the first entrance of a return.}

The two sums of later speeds in~\eqref{eq:three-mark-angular} appear to require the last reflection. At a return $2,3,2$ their common terminal contribution can be evaluated at the first entrance. Its coefficient is a derivative of the corrected product, up to a lower order error.

\begin{proposition}[The common terminal contribution at a return]\label{prop:three-common-terminal}
Use the retained histories and transfer estimates of~\autoref{lem:three-mark-angular} up to the entrance $a$ of a return $a,j,c$ with labels $2,3,2$. Write $x=\vb^1(l_a)$, $d=2\vbtot+\vb^1$, $E=\ve_3$ and $q=ST/2-Ed$. In~\eqref{eq:lamantin-terminal-remainder} and~\eqref{eq:lamantin-terminal-third} let $L_h^0$ denote the expression with the two weights replaced by
\bse
\bel{eq:three-local-terminal-weights}
 p_{1,h}^0=-\vbtot(r_h),\qquad
 p_{2,h}^0=-(\vbtot+\vb^1)(r_h).
\ee
Use the terminal weight at $c$ of~\eqref{eq:lamantin-return-cut}. Then the earlier sum in~\eqref{eq:lamantin-return-sums} satisfies
\bel{eq:three-common-terminal}
 D_{<a}=-\sum_{h<a}L_h^0+2\vbtot(l_a)(Eq)(l_a)+O_{L,N_*}(1).
\ee
\ese
The bound is uniform in the rank and the length of the earlier alternations. The right side needs no trace after $l_a$.
\end{proposition}
\begin{proof}
\noindent{\bf 1.} \emph{The two weights.}
Under reflection the increments of $\vbtot$ and $\vbtot+\vb^1$ are respectively $u_h\mathbf1_{\{A_h=1\}}$ and $u_h\mathbf1_{\{A_h=2\}}$ up to rapidly decreasing errors. At the return write $\vb(l_a)=(x,y,z)$. Then $u_a=y-x$, $u_c=z-y$ and $s_c^*=y+z$ to this accuracy. To evaluate the truncation in~\eqref{eq:lamantin-return-parameters}, first take the future null representative. The two incoming signs give $x>y>z$, and $y+z\geq0$ by causality. Thus $y>0$ and $z=-xy/(x+y)<0$. In particular $0\leq y+z\leq y-z$. The function $\min(v,\max(0,s))$ is Lipschitz for $v\geq0$, so returning to the actual velocities preserves the rapid error without dividing by the speed. Hence $2\alpha(-u_c)=-u_c+s_c^*=2y$ to this accuracy, and $u_a+\alpha u_c=-x$. Summing first up to $l_a$ and then including these two terms gives, for $g=1,2$ and any fixed $M$,
\bel{eq:three-common-terminal-shift}
 p_{g,h}(\alpha)=p_{g,h}^0+\vbtot(l_a)+O_{L,M}(\rho_h^{-M}).
\ee
Here the free and reflection errors are summed from $r_h$ onward. Their products with the polynomial coefficients of the weights have bounded sum.

\smallskip
\noindent{\bf 2.} \emph{The coefficient of a common shift.}
Let $X_h$ have the components of $E(l_h)$ frozen in the reference frame and let $K_1,K_2$ be as in~\eqref{eq:lamantin-corrected-j}. Adding the same scalar to both weights changes $L_h$ by that scalar times
\bel{eq:three-terminal-slope}
 -4\Delta_h(K_1+K_2)
 +2\mathbf1_{\{A_h=1,2\}}X_h^2u_h
\ee
up to a rapidly decreasing error. At wall $3$ this follows directly from~\eqref{eq:lamantin-terminal-third}. At the other walls the coefficient read from~\eqref{eq:lamantin-terminal-remainder} is
\be
 2uE\chi-2(E^2-X_h^2)u+2\chi Eu
 +2(Eu-u\chi)\tau-4V\Delta_h(zC_1).
\ee
Use here the local notation of~\eqref{eq:lamantin-corrected-j}, in particular $z=\vb^2-\vb^1$. Substituting $2\Delta_h(C_1C_2)=Eu-u\chi$ and $K_1+K_2=E(C_1C_2)-C_1C_2\tau+zC_1V$ gives~\eqref{eq:three-terminal-slope} since $E,\tau,V$ are protected at these walls.

\smallskip
\noindent{\bf 3.} \emph{Summing with a fixed direction.}
Freeze $X_a$ at $l_a$. By the frame tail in~\autoref{lem:three-mark-angular}, replacing $X_h^2u_h$ by $X_a^2u_h$ costs at most a power of $1+\log\rho_h$ per passage. Indeed the frozen coefficients differ by $\preceq\rho_h^{-1}$ and the second derivatives cost $\preceq\rho_h$. The increments of $d$ are $u_h$ at walls $1,2$ and zero at wall $3$ to rapid accuracy through two fixed derivatives. Thus the sum of the second terms of~\eqref{eq:three-terminal-slope} is $2X_a^2d(l_a)$ up to a power of $1+\log\rho_a$ with constants depending on $L,N_*$. The first terms telescope, including the summable errors on the flights. At $l_a$ we have
\be
 -4(K_1+K_2)+2X_a^2d
 =-2Eq+4C_1C_2\tau-4zC_1V+2(X_a^2-E^2)d .
\ee
The last three terms cost $\preceq\rho_a^{3\eta}$ by~\eqref{eq:three-mark-low-fields} and the first velocity derivative bound. After multiplication by $\vbtot(l_a)\preceq\rho_a^{-1}$ they tend to zero. The initial terms are bounded at fixed $L$. Taking the negative sum as in~\eqref{eq:lamantin-return-sums} proves~\eqref{eq:three-common-terminal}.
\end{proof}

The bounded error in~\eqref{eq:three-common-terminal} is appropriate for comparison with a growing earlier sum. It cannot be used as an error in the small exit interval of~\eqref{eq:three-incoming-strip}.

\paragraph{Two events measurable at the first entrance.}
In the range of~\eqref{eq:three-mark-wide} consider its small exits with $C P_+^2\leq\kappa R_N^2/2$. For fixed $L,N_*$ and sufficiently large $N$, at least one of the following inequalities holds outside the exceptional set in~\autoref{cor:three-mark-wide}:
\bse
\bel{eq:three-return-prefix-loss}
 -\sum_{h<a}L_h^0\geq
 \frac{\kappa}{8}\bigl(R_N^2+P_a^2+J_{<a}\bigr),
\ee
\bel{eq:three-return-derivative-loss}
 2\vbtot(l_a)(Eq)(l_a)\geq
 \frac{\kappa}{8}\bigl(R_N^2+P_a^2+J_{<a}\bigr).
\ee
\ese
Indeed $R_N\to\infty$ absorbs the bounded error in~\eqref{eq:three-common-terminal}, and $J_{<a}$ in~\eqref{eq:lamantin-return-sums} uses only earlier entrances. For a fixed group index $N$ both inequalities can be tested at each candidate entrance $a$ before knowing whether the next two labels will be $3,2$. When summing over candidates one must count their union under the original law. Neither condition asserts that a small exit will occur.

\paragraph{A necessary reversal of the shear before a small exit.}
The derivative in~\eqref{eq:three-return-derivative-loss} has a sign. With the correction fixed by the momentum constraint in Section~\ref{sec:three-total-variation}, it is the second derivative of the velocity that enters with a minus sign. To estimate the remaining derivative of the product, we use the preceding gravitational reflection and the two symmetry reflections on opposite sides of wall $3$.

\begin{corollary}[Size and sign of the preceding change of shear]\label{cor:three-return-reversal}
Consider the small exits of~\autoref{cor:three-mark-wide} in the range~\eqref{eq:lamantin-fiber-width}, with the retained histories of~\autoref{prop:three-common-terminal} and the reflected ray comparison of~\autoref{cor:three-mark-prior-torsion} below. Write $h$ for the reflection at wall $1$ immediately preceding $a,j,c$ and $P_h=(ST)(l_h)/2$. For sufficiently small $c_7$ and sufficiently large $N$ at fixed $L,N_*$, outside the exponentially small exceptional sets of the spatial estimates,~\eqref{eq:three-return-derivative-loss} implies
\bel{eq:three-return-reversal}
 -P_aP_h\gtrsim_L R_N^2+P_a^2+J_{<a}.
\ee
In particular $S(l_h)S(r_h)<0$ and $|P_h|\gtrsim_L R_N+\sqrt{J_{<a}}$. The alternative~\eqref{eq:three-return-prefix-loss} alone gives no such conclusion.
\end{corollary}
\begin{proof}
\noindent{\bf 1.} \emph{The signed second derivative.}
As in Step~{\bf 4} of~\autoref{cor:three-mark-prior-torsion} below, reducedness forces the preceding label $1$. This uses no deficit estimate. Put $b_*=\vbtot(l_a)$, $x=\vb^1(l_a)$ and $V=v_a+v_c$ with $v_i=-u_i$. The null parametrization in~\eqref{eq:lamantin-return-angle} gives $b_*\asymp x\asymp V$, $v_h=2x$ up to rapid errors and $\gamma=2x/V$ bounded with $\gamma-1$ bounded away from zero. Indeed $x>y>z$ on the null representative, $z=-xy/(x+y)$ and $V=x-z$. Thus $1\leq V/x\leq3/2$ there.

At $l_a$, $q=P-Ed$ with $P=ST/2$. Apply~\eqref{eq:three-second-component}. The Lorentzian square of $E\vb$ is nonnegative up to rapid errors by the differentiated free constraint. Restoring the derivative of the frame coefficients costs at most $\preceq\rho_a^\eta$ by~\eqref{eq:three-mark-low-fields} and the first velocity estimate. Since $b_*\preceq\rho_a^{-1}$ and $d\asymp b_*$, we obtain
\bel{eq:three-return-curvature-sign}
 2b_*(Eq)(l_a)\leq 2b_*(EP)(l_a)
       -\frac{b_*}{d(l_a)}(Ed(l_a))^2+o_L(1).
\ee

\smallskip
\noindent{\bf 2.} \emph{The two logarithmic derivatives.}
At $h$ the torsion and $E$ are protected through one derivative. At $a$ the incoming shear is active. Thus we can divide by $T(l_h)$ and $S(l_a)$, using the active margins and the rapidly decreasing free errors. The two completed transfers give
\bse
\bel{eq:three-return-two-slopes}
 \begin{aligned}
 2x(E\log|T|)(l_a)&=P_a-P_h+O_L(1),\\
 V(E\log|S|)(l_a)&=P_+-P_a+O_L(1).
 \end{aligned}
\ee
For the first line use~\eqref{eq:three-cancellations} at $h$ and the bound on $E_hu_h$ in Step~{\bf 4} of~\autoref{cor:three-mark-prior-torsion} below. The latter follows from the bounded transverse velocity at $a$ by the single reflection and does not use a lower bound at $r_c$. For the second use~\eqref{eq:three-mark-middle} and the velocity derivative bounds at $a,c$ in~\eqref{eq:lamantin-return-bounds}. The algebraic parts of $\chi$ multiplied by the speeds are negligible by~\eqref{eq:three-restart-fields}, applied also at $h$ since consecutive scales differ by at most powers of $N$. The product rule now gives
\bel{eq:three-return-signed-slope}
 2x(EP)(l_a)=
 -P_aP_h-(\gamma-1)P_a^2+\gamma P_aP_++O_L(|P_a|).
\ee
\ese

\smallskip
\noindent{\bf 3.} \emph{Absorption.}
At a first small exit the width bound and protection at $c$ give $|P_+|\lesssim_L c_7 R_N$ up to rapid errors. Bound $\gamma|P_aP_+|+O_L(|P_a|)$ from above by $(\gamma-1)P_a^2/2+C_L(1+c_7^2R_N^2)$. In~\eqref{eq:three-return-curvature-sign} use~\eqref{eq:three-return-derivative-loss} and $x/b_*\asymp1$. Choosing $c_7$ sufficiently small and then using $R_N\to\infty$ proves~\eqref{eq:three-return-reversal}. Division by $|P_a|$ and the arithmetic-geometric mean inequality give the asserted size of $P_h$. The torsion has the same sign at $l_h,r_h,l_a$. The free-flight error in the product from $r_h$ to $l_a$ remains negligible even after multiplication by $P_h$, proving the shear reversal.
\end{proof}

\paragraph{Stopping the two sums at the preceding gravitational entrance.}
Both alternatives can be detected before the shear changes. For an entrance $h$ at wall $1$, evaluate $L_h^0$ by~\eqref{eq:three-local-terminal-weights} and~\eqref{eq:lamantin-terminal-remainder}, substituting the reflection of the incoming velocity for the outgoing velocity and retaining the incoming $C_1$ in both traces of $zC_1$. Denote this value by $\widehat L_h^0$. Put
\bel{eq:three-gravity-prefix}
 D_h^0=-\sum_{i<h}L_i^0-\widehat L_h^0,\qquad
 D_h^1=-\sum_{i<h}L_i((1+\theta_h)/2),\qquad
 \theta_h=\min\bigl\{1/2,(s_h^*)_+/|u_h|\bigr\},
\ee
where the weights in the second sum end at $m=h$ in~\eqref{eq:lamantin-terminal-weights}. In particular neither sum requires the next wall label.

\begin{corollary}[Earlier sums at the entrance of wall $1$]\label{cor:three-gravity-prefix}
In the setting of~\autoref{cor:three-return-reversal}, with the same exceptional sets, one has
\bel{eq:three-gravity-necessary}
 D_h^0\gtrsim_L R_N^2+P_a^2+J_{<a}
 \quad\text{or}\quad
 D_h^1\gtrsim_L R_N^2+P_a^2+P_h^2+J_{<a}.
\ee
\end{corollary}
\begin{proof}
\noindent{\bf 1.} In~\eqref{eq:three-return-prefix-loss} the last index is $h$. The transfer at wall $1$ protects $C_1$. The two substitutions defining $\widehat L_h^0$ therefore cost rapidly decreasing errors times polynomial factors, giving the first bound.

\smallskip
\noindent{\bf 2.} Otherwise use~\eqref{eq:three-return-reversal}. The sum of the first two velocity components is preserved at wall $1$ up to rapid errors. In the notation of Step~{\bf 1} above, $s_h^*=x+y$ and $|u_h|=2x$ to this accuracy, so $\theta_h\geq1/3$ for large $N$. The incoming and outgoing values of $B$ at $h$ are bounded by $C_L$. Indeed the outgoing value agrees with $B_a$ up to a free error, and their change across $h$ is bounded by the estimate for $E_hu_h$ used in~\eqref{eq:three-return-two-slopes}. Here only the velocity estimate in~\eqref{eq:lamantin-return-bounds} is used, independently of the exit width.

Apply~\autoref{prop:lamantin-terminal-weight} to the completed prefix ending at $h$. The transfer and comparison estimates restrict to this prefix, and the weight lies in the permitted interval by construction. In~\eqref{eq:lamantin-terminal-identity} the initial square, the term with $\Pi_h$ and both sums of squares are nonnegative up to bounded errors by the reverse speed signs and the choice of weight. Thus~\eqref{eq:lamantin-terminal-traces} and $P(r_h)=P_a$ up to rapid errors give
\bel{eq:three-gravity-signed}
 D_h^1\geq\theta_h P_h^2-(1+\theta_h)P_hP_a-C_L(1+|P_h|).
\ee
Absorb the linear term in half the first square and use~\eqref{eq:three-return-reversal} for the mixed term. The remaining constant is absorbed since $R_N\to\infty$.
\end{proof}

\paragraph{Counting first exits.}
For each dyadic $N$ let $M_N$ be the supremum of $\max(0,D_h^0,D_h^1)$ over reached wall $1$ entrances before either mark and before the end of the block $[N,2N)$, including earlier blocks, with empty supremum zero. Let $F_N$ consist of the first small exits in this block covered by the corollary, before removing the exceptional sets $Z_N$ of its spatial estimates. For any one law $\mu_b$ of~\eqref{eq:three-mark-weighted-law} below and sufficiently large dyadic $M$ at fixed $L,N_*$,
\bel{eq:three-gravity-single-law}
 \sum_{N\geq M}\mu_b(F_N)
 \leq\mu_b\Bigl\{\sup_{N\geq M}M_N/R_N^2\geq c_L\Bigr\}
 +\|w_b\|_\infty\sum_{N\geq M}\mu(Z_N).
\ee
Both sums and the supremum run over dyadic indices. Indeed the first exits are disjoint and each retained exit supplies an earlier entrance in the supremum. This avoids counting partners of an entrance. The probability of the supremum still requires an estimate.

\subsection{Projected initial coordinates and the first small exit}
\paragraph{Longitudinal variation on the stopped set.}
We use the original parameters $\theta,\eta$ of~\eqref{eq:elephant-seed}, with $B_L=L$, and work under one projected law. An auxiliary weight on the ideal endpoint allows us to compare actual first small exits without renormalizing the mass at successive cuts.

\begin{lemma}[The two initial coordinates after projection]\label{lem:three-mark-coordinate}
Use the projected boxes of~\autoref{prop:lamantin-direction} below, with the accuracy specified in~\autoref{subsec:lamantin-longitudinal}, and the stopped estimates of~\autoref{lem:three-mark-extension}, including the initial variation, energy and local dependence hypotheses of~\autoref{prop:continuation-observed-speeds}. In one box fix the center and the noises. Take the extended ideal endpoint $\xi$ of~\autoref{lem:three-mark-extension}. In~\eqref{eq:lamantin-transverse-scale} use the unit transverse vector $\mathsf n$ at this endpoint and the fixed initial position $P_y$. Put $\zeta=-L\mathfrak w(t_0)$. At fixed $\xi$ we have
\bel{eq:three-mark-longitudinal}
 c(\eta_2-\eta_1)\leq\zeta_2-\zeta_1\leq C(\eta_2-\eta_1)
 \qquad(\eta_1<\eta_2).
\ee
The image of parameter measure on the box has bounded density with respect to $d\xi\,d\zeta$. It may be restricted to any measurable set of reached histories without renormalization.
\end{lemma}
\begin{proof}
\noindent{\bf 1.} \emph{The cutoff in the two parameters.}
We verify that the sum of the increments in~\eqref{eq:three-stopped-extension} has Lipschitz constant $O(e^{-cL^{1/3}})$ also in $\theta,\eta$. On the open portions in that construction the weaker derivative test gives~\eqref{eq:observed-speed-profile} as in~\autoref{prop:three-mark-continuation}. We need orders growing with the radius for the cutoff. Use~\eqref{eq:three-variation-reached-sum} before extracting any order. Its constant is independent of $j$, and extraction costs $(j!)^s z_1^{-j}$. Thus at radial scale $R$, for $j$ up to the power of $\log R$ needed in~\eqref{eq:three-mark-list}, a unit initial variation satisfies
\be
 \|\ehat^j U'\|_\infty
 \le (j!)^s (C R^C)^j
             \exp\bigl(C(1+\log R)^{2+\beta/2}\bigr).
\ee
These orders at each cut use its own scale and the old cutoff. Implicit differentiation of the cut uses the incoming speed as in~\autoref{lem:three-mark-extension}. The product rule, the incoming margin and the extra spatial order for the time derivative therefore bound the local Lipschitz constants of the earlier tests by $\exp(C(1+\log R)^C)$. The same bound holds for the continuous gaps. In~\eqref{eq:lamantin-direction-variation} and at the moving ends this cost is absorbed by the exponential in $R^{1/3}$. On a parameter segment each increment is extended by zero as in~\eqref{eq:three-stopped-boundary}. At each endpoint of an open component its length or one of its cutoff factors tends to zero. For different components compare with the two intervening boundary points and sum. This proves the claim without continuing the solution across the gaps. This argument uses the tests through the start of each portion only.

\vskip.2cm
\noindent{\bf 2.} \emph{The initial slope.}
The leading endpoint is a regular function of $\theta+u$ alone, with $u=y^3$. The error in the initial data after projection is exponentially small through one parameter derivative. Thus at fixed $\eta$ the map $\theta\mapsto\xi$ is uniformly bi-Lipschitz, and at fixed $\xi$ we have $|\Delta\theta|\leq C e^{-cL^{1/3}}|\Delta\eta|$. Orient $\mathsf n$ by $G(\partial_\theta p_\theta,\mathsf n)>0$. For the latter comparison freeze this vector at its common endpoint value and write $\widetilde\zeta=-L Q(t_0)/(2\mathfrak a(t_0))$ with this frozen vector in $\mathfrak a(t_0)$. Thus $\widetilde\zeta=\zeta$ at the two ends of the chord. Equality in the interior is unnecessary. On the segment between the two initial parameters the initial direction stays within $O(e^{-cL^{1/3}})$ of this same direction. Consequently the calculation of~\eqref{eq:lamantin-initial-slope} at fixed $\theta,\mathsf n$ gives
\be
 \partial_\eta\widetilde\zeta=
 \frac{Lm(u)(3+p_{\theta,1}(u)-p_{\theta,3}(u))}
      {\mathfrak a(t_0)}+O(Le^{-cL^{1/3}}),\qquad
 |\partial_\theta\widetilde\zeta|\lesssim L .
\ee
The first term is bounded above and separated from zero. The term from varying $\theta$ along this chord costs $O(Le^{-cL^{1/3}})|\Delta\eta|$. Integration therefore proves~\eqref{eq:three-mark-longitudinal}. Only initial data are used inside this segment. The two successive changes of one variable give the density bound also on disconnected subsets.
\end{proof}

\paragraph{Comparing the first small exits under a single law.}
Fix $L$ sufficiently large. For each sufficiently large dyadic $N_0$ choose once for the entire tail the measure $\sigma_b$ of~\autoref{lem:lamantin-point-cost} on the common cylinder $I$, with the additional restrictions through the block covering depth $\lceil C_5N_0\rceil$. Write $w_b=d\sigma_b/d\xi$, extended by zero off $I$. By Step~{\bf 4} of~\autoref{prop:lamantin-one-set} the following weight on the original joint measure is bounded for each fixed $N_0$.
\bel{eq:three-mark-weighted-law}
 d\mu_b=w_b(\xi)\,d\mu,\qquad
 \|w_b\|_\infty\lesssim_L (1+N_0)^C .
\ee

For dyadic $N\geq N_0$ let $\mathcal E_N$ denote the first small exits on $G$ of entrance index in $[N,2N)$ before a derivative mark. Retain also the tests~\eqref{eq:three-mark-two-orders} from $N_0$ onwards and give priority to either derivative failure at an entrance. Within each parameter box fix the noises, center and $\xi$, and group these exits by their rank $i$ among the reflections from $t_0$. The additional tests restrict the histories without changing the extended endpoint, $G$ or the sets $S_N$ of~\eqref{eq:three-stopped-relative}. The measure $\mu_b$ is finite and need not be normalized. For fixed $\varepsilon>0$ put
\bel{eq:three-mark-distance}
 \delta_N=\frac1{N\ell(N)^{2+\varepsilon}} .
\ee
Let $\mathcal F_N$ consist of points of $\mathcal E_N$ with a set of positive $\zeta$-length of other points in the same group at distance greater than $\delta_N$ in $\zeta$.

\begin{proposition}[Mass of first exits and mean number of ranks]\label{prop:three-mark-comparison}
Use~\autoref{lem:three-mark-coordinate}, the finite-stage and stopped comparisons above, and the geometric hypotheses of~\autoref{lem:lamantin-common-word} below. For one sufficiently large fixed $L$ there is $c_L>0$ independent of $N_0$ such that
\bel{eq:three-mark-two-points}
 \mu_b\Bigl(\bigcap_{N}S_N\Bigr)+
 \sum_{\substack{N\geq N_0\\N\ {\rm dyadic}}}\mu_b(\mathcal F_N)
 \geq c_L .
\ee
Here $S_N$ are the original sets of~\eqref{eq:three-stopped-relative}. At every such pair the complete lists of reflected walls agree through both exits. In particular, if the sum of the measures of $\mathcal F_N$ tends to zero along a sequence of starting indices, the original joint measure of the surviving centers is positive.
\end{proposition}
\begin{proof}
\noindent{\bf 1.} \emph{Mass at the beginning of the comparison.}
On each vertical segment, the spatial change of~\autoref{lem:three-mark-extension}, whose range contains the common cylinder $I$, gives a density bounded above and below on $I$. As in~\autoref{lem:lamantin-point-cost}, the initial digit restrictions and vertex exclusions leave $\sigma_b$-mass at least $3/4$ before index $N_0$. The finite-stage argument following~\eqref{eq:three-stopped-series} excludes the derivative mark there as well. Hence $\mu_b(S_{N_0})$ is bounded below independently of $N_0$. By~\eqref{eq:three-mark-weighted-law} the two absolute derivative losses from~\autoref{prop:three-mark-recent} and~\autoref{lem:three-mark-angular} cost in total at most $C_L(1+N_0)^C e^{-cN_0}$. Indeed the moment estimate bounds the first loss by~\eqref{eq:three-mark-moment}. For the two extra orders use the exceptional sets of~\autoref{prop:three-mark-restart} before restricting to indices above $N_0$, as in Step~{\bf 1} of~\autoref{lem:three-mark-angular}. Thus the constants in these absolute estimates do not depend on $N_0$.

\vskip.2cm
\noindent{\bf 2.} \emph{A mean count of ranks.}
Step~{\bf 3} of~\autoref{prop:lamantin-one-set} bounds every possible rank through the group by $C_L(N+\sum_{j\leq C_LN}a_j(\xi))$, including the preceding visits. The fixed prefix costs a constant. For a subsequent block of length $\lceil R\rceil$, the conditional law of the block given its prefix is dominated by $2/\pi_*$ times conditional length. Indeed its normalizing probability is at least $\pi_*/2$, and the subsequent conditional measures have mass one. By~\eqref{eq:lamantin-digit-tail} and truncation in~\eqref{eq:lamantin-one-digits},
\bel{eq:three-mark-mean-rank}
 \int_I\Bigl(N+\sum_{j\leq C_L N}a_j(\xi)\Bigr)\,d\sigma_b(\xi)
 \lesssim_L N\ell(N).
\ee
In fact each digit has mean at most $C\sum_{r\leq R(1+\log R)^{9/8}}1/r$ in that block. This estimate is uniform in the number of blocks with both restrictions.

\vskip.2cm
\noindent{\bf 3.} \emph{The cost of isolated exits.}
For each fixed rank and the other fixed variables, the subset having no positive length of partners has essential diameter at most $\delta_N$ in $\zeta$. Otherwise two separated neighborhoods of its essential support supply partners of positive length. On each box the Borel change to $(\xi,\zeta)$, with the remaining variables unchanged, is injective and has a Borel inverse on its image. Integrating the indicator in the partner coordinate therefore gives measurable sets, even for disconnected sections. By~\autoref{lem:three-mark-coordinate}, summing over the finitely many boxes at fixed $L$ and integrating~\eqref{eq:three-mark-mean-rank} gives
\be
 \mu_b(\mathcal E_N\setminus\mathcal F_N)
       \lesssim_L N\ell(N)\delta_N=\ell(N)^{-1-\varepsilon}.
\ee
The sum over dyadic $N\geq N_0$ tends to zero. Subtracting these losses and those of Step~{\bf 1} proves~\eqref{eq:three-mark-two-points}. For each fixed starting index $\mu_b\ll\mu$, so one sufficiently small tail suffices.

\vskip.2cm
\noindent{\bf 4.} \emph{The two histories.}
The base point and the endpoint of the comparison ray agree. Apply the chamber argument at the beginning of the proof of~\autoref{lem:lamantin-common-word} below separately to each history. At a free endpoint of radius $d$, the mirror margin $cd^{-2/3}$ dominates the phase error and the change to the extended direction of~\autoref{lem:three-mark-extension}. Each history therefore gives a prefix of the same ordered list of crossings. A direct passage adds no crossing. Equal rank implies identical prefixes, and hence the same final chamber. Neither the final chamber nor the times were prescribed in comparing the histories.
\end{proof}

\paragraph{Counting returns through wall 3 on a common ray.}

For exits preceded by $2,3,2$ we can dispense with the mean digit estimate~\eqref{eq:three-mark-mean-rank}. The sum of the first two components of the reflected null vector measures how many such returns can occur, regardless of the lengths of the intervening alternations.

\begin{lemma}[Contraction at successive returns through wall $3$]\label{lem:three-return-ray-count}
Fix the center, noises and $\xi$ as in~\autoref{prop:three-mark-comparison}. On the ray of~\eqref{eq:lamantin-common-crossings} below write $\sigma_i=z_i^1+z_i^2$. If $a,j,c$ are consecutive crossings with labels $2,3,2$, then
\bel{eq:three-ray-quarter}
 0<\sigma_c<\sigma_a/4,\qquad |\widehat u_c|\leq\sigma_a.
\ee
Consequently the number of such triples with $\sigma_a\in[r,R]$, $0<r\le R$, is at most $1+\log(R/r)/\log 4$. Under the stopped comparisons of~\autoref{prop:three-mark-comparison}, the number of distinct terminal ranks of these triples realized in $\mathcal E_N$ on the whole $\zeta$ fiber is $O_L(N)$.
\end{lemma}
\begin{proof}
\noindent{\bf 1.} Write $z_a=(x,y,z)$. The two permutations give $z_j=(y,x,z)$ and $z_c=(y,z,x)$. The incoming signs imply $x>y>z$. Future nullity gives $y+z\geq0$, hence $y>0$ and $z=-xy/(x+y)$. Thus
\bel{eq:three-ray-quarter-exact}
 \frac{\sigma_c}{\sigma_a}=\frac{y^2}{(x+y)^2},
 \qquad |\widehat u_c|=y-z=\frac{y(2x+y)}{x+y}\leq x+y.
\ee
Walls $1,2$ preserve the sum and each crossing of wall $3$ decreases it by the absolute incoming normal speed. Successive middle crossings are distinct. The next initial crossing is at or after $c$, so the bound follows by geometric progression.

\smallskip
\noindent{\bf 2.} By Step~{\bf 4} of~\autoref{prop:three-mark-comparison}, all reached lists on this fiber are prefixes of one ray. At a realized terminal rank $c$, the polynomial lower bound for $|u_c|$ and~\eqref{eq:lamantin-common-speeds} below give $|\widehat u_c|\geq \exp(-C_L N)$. Indeed $D_c\asymp_L 2^{k_c/2}$, $k_c<2N$, the comparison error is smaller than half the lower bound and the initial scale factor is bounded above at fixed $L$. The initial sum is bounded on the preparation boxes. Apply the first step to this entire range. No one history has to reach all the indicated exits.
\end{proof}

\begin{corollary}[Isolated first exits after a return through wall $3$]\label{cor:three-return-isolated}
Restrict $\mathcal E_N$ to the triples of~\autoref{lem:three-return-ray-count}, or to any measurable subset of these exits. For a fixed $d_N>0$ let $I_N$ consist of those points of the restriction having no set of positive $\zeta$-length of partners in the restriction at the same rank and distance greater than $d_N$ on their fiber. Then
\bel{eq:three-return-isolated}
 \mu_b(I_N)\lesssim_L N d_N .
\ee
In particular the losses are summable over dyadic groups for
\bel{eq:three-return-spacing}
 d_N=\frac{1}{N\ell(N)\bigl(1+\log\ell(N)\bigr)^{1+\varepsilon}},
 \qquad \varepsilon>0 .
\ee
\end{corollary}
\begin{proof}
For each rank the isolated subset has essential diameter at most $d_N$ by the support argument in Step~{\bf 3} of~\autoref{prop:three-mark-comparison}. Apply the preceding count before integrating the bounded density of~\autoref{lem:three-mark-coordinate} against $w_b(\xi)$. Its integral in $\xi$ is one for the weight alone. The fixed boxes and remaining parameters cost a constant depending only on $L$. For $N=2^m$ the resulting series is bounded by a constant times $\sum_{m\geq2}1/(m(\log m)^{1+\varepsilon})$.
\end{proof}

In particular the restriction may impose either inequality in~\eqref{eq:three-gravity-necessary}. The gain in separation concerns the longitudinal coordinate. It does not bound the mass of exits with separated partners.

\subsection{Signed comparisons of the outgoing traces}
\paragraph{A signed comparison at a fixed longitudinal coordinate.}
Take $B_L=L$ and a first small exit $v=r_i$ with $N\leq k_i<2N$. Write $C^+(v)$ for the protected coefficient, so that $(ST)(v)/2=2C^+(v)Z_i^+$ by~\eqref{eq:lamantin-outgoing} below. In the outgoing chamber $V$ put $x=(\xi-X_V)/Y_V$ and $\kappa_0=\sqrt{15/2}$. On one oriented arc the transverse unit vector is $\mathsf n=\varsigma k'(\xi)+q_*k(\xi)$, with $\varsigma=\pm1$ fixed and $q_*$ bounded. In~\eqref{eq:lamantin-scale-product} below, the term $h(V\mathsf n)$ therefore equals $\varsigma\kappa_0x+O_L(e^{-cN})$ by~\eqref{eq:lamantin-point-affine} and~\eqref{eq:lamantin-point-range}. Since $\zeta=-L\mathfrak w(t_0)$, we obtain for every fixed $m$
\bel{eq:three-mark-drift}
 \mathcal R=L(\mathfrak w(v)-\mathfrak w(t_0)),\qquad
 \frac{2LC^+(v)}{\mathfrak a(v)}Z_i^+
 =-\zeta+\varsigma\kappa_0 x+\mathcal R+O_{L,m}(N^{-m}).
\ee
Compare two first small exits $v_j=r_{i_j}$ on this arc with the same $\zeta$ in the same outgoing chamber. Subtracting~\eqref{eq:three-mark-drift} gives
\bel{eq:three-mark-drift-area}
 |\Delta\mathcal R+\varsigma\kappa_0\Delta x|
 \leq 2L\sum_{j=1}^2\frac{|C^+(v_j)Z_{i_j}^+|}{\mathfrak a(v_j)}+O_{L,m}(N^{-m}).
\ee
When $2L|Z_{i_j}^+|/\mathfrak a(v_j)\lesssim_L N^{-1}$, the first term is at most $C_LN^{-1}\max_j|C^+(v_j)|$. The compensating slope has sign opposite to $\varsigma$ whenever the right-hand side is small compared with $|\Delta x|$. This is a necessary relation on pairs, not a bound for their probability.

For a final return $2,3,2$ use~\autoref{cor:three-mark-wide} and the comparisons of~\autoref{prop:lamantin-point-return}. In~\eqref{eq:lamantin-point-opposition}, $\omega\leq v_c$, $\theta\leq1$ and $|\alpha_c|\asymp L^{-1}$. Hence~\eqref{eq:three-mark-middle} with $\epsilon<1/2$ gives, when $\lambda|A_c^-|\leq c_*N/L$,
\bel{eq:three-mark-incoming-sign}
 \frac{\det(U_0)}{\alpha_c}(P_c-\theta P_a)
 \leq-\sqrt{2(1-\lambda\theta)}+C c_*+o_L(1)\leq-\frac12 .
\ee
Here $c_*$ is sufficiently small and $N$ sufficiently large at fixed $L$, since $\lambda\theta\leq1/4$. The exceptional sets for dyadic $N\geq N_0$ cost at most $C_L(1+N_0)^C e^{-c_\epsilon N_0}$ under the single measure~\eqref{eq:three-mark-weighted-law}. This sign concerns the incoming products and gives no lower bound for either outgoing coefficient.

\paragraph{The torsion before a return with large shear.}
The signed product in Step~{\bf 2} of~\autoref{cor:three-mark-wide} gives more information than its square. In particular a small torsion at the last exit cannot account for an insufficient earlier sum if the torsion has just changed sign.

\begin{corollary}[Three torsion values at the first small exit]\label{cor:three-mark-prior-torsion}
In~\autoref{cor:three-mark-wide} consider consecutive reflections $a,j,c$ at walls $2,3,2$ with the first small exit at $r_c$. Use the initial margins and the wall rate of~\autoref{lem:lamantin-last-update} below and the preceding comparison with the ray. Outside a set of $\mu$-measure $O_L(e^{-c_1N})$ for some $c_1>0$, the deficit~\eqref{eq:lamantin-fiber-deficit} with $\kappa_2$ sufficiently small implies
\bse
\bel{eq:three-mark-signed-pair}
 P_a P_+\gtrsim_L R_N^2+P_a^2+J_{<a},\qquad
 |S(l_a)|\asymp |S(l_c)|\asymp |S(r_c)|\gtrsim_L N R_N .
\ee
The values $T(l_a),T(l_c),T(r_c)$ have the same sign and satisfy
\bel{eq:three-mark-prior-torsion}
 |T(l_a)|\asymp_L |T(l_c)|\asymp_L |T(r_c)|\asymp_L N^{-1}.
\ee
\ese
The two reflections immediately before $a$ are at walls $2,1$, of ranks $d,h$, respectively. At the preceding exit at wall $2$ and the next entrance at wall $1$ we have
\bel{eq:three-mark-previous-exit}
 |T(r_d)|\asymp_L N^{-1},\qquad
 \frac{|S(r_d)|}{N}
 +|u_h|\,\bigl|E_h\log|T(l_h)|\bigr|\gtrsim_L R_N .
\ee
Here the spatial derivative is taken at the fixed time $l_h$. These conclusions use no upper bound on the protected shear.
\end{corollary}
\begin{proof}
\noindent{\bf 1.} \emph{The signed term.}
Keep $\gamma P_aP_+$ in~\eqref{eq:lamantin-return-cut} after substituting for $\chi_a$ as in~\autoref{cor:three-mark-wide}. With $\mathcal D\gtrsim R_N^2$ as there, we have
\bel{eq:three-mark-signed-cut}
 \gamma P_aP_+
 =\mathcal D-D_{<a}+J_{<a}+(\gamma-1)P_a^2+O_L(1+|P_a|).
\ee
Since $\gamma$ is bounded and $\gamma-1$ is uniformly positive,~\eqref{eq:lamantin-fiber-deficit} gives the first inequality of~\eqref{eq:three-mark-signed-pair} for large $N$. In particular $P_a,P_+$ have the same sign and $|P_+|\gtrsim_L R_N+|P_a|$. The small exit gives $|T(r_c)|\lesssim N^{-1}$ and hence $|S(r_c)|\gtrsim_L N R_N$. At both passages through wall $2$ the shear is protected. Its change at wall $3$ is $-f_j W(l_j)$ up to rapid errors. By~\eqref{eq:three-restart-fields} and the speed bound this change is $o_L(1)$ as $N$ tends to infinity at fixed $L$. Thus the three shear values have the same sign and their ratios tend to one.

\vskip.2cm
\noindent{\bf 2.} \emph{The torsion at the first entrance.}
Prior to the first small exit, the last update argument in~\eqref{eq:lamantin-update-tail} gives $|T(l_a)|\gtrsim_L N^{-1}$. Indeed only wall $2$ updates this coefficient in~\eqref{eq:three-transfer-table}, the last such exit was unmarked, and the prescribed threshold is nonincreasing. The initial margin applies if there was no such exit. Thus
\be
 |P_a|\gtrsim_L |S(r_c)|/N\gtrsim_L |P_+|.
\ee
Together with Step~{\bf 1} this gives comparability of the two products and of the two torsion values, with matching signs.

\vskip.2cm
\noindent{\bf 3.} \emph{The intervening value.}
By~\eqref{eq:lamantin-point-weights} and the final transfer,
\be
 P_c-\theta P_a-\lambda P_+
 =\theta x_a-\lambda x_c+\theta e_{ac}
    -\omega(\chi_c-\chi_a)+o_L(1),
 \qquad x_h=E_hu_h .
\ee
Here $\omega\leq v_c$, so~\eqref{eq:three-mark-middle} and the first estimate in~\eqref{eq:lamantin-return-bounds} bound the right side by $O_L(1)$ independently of the ratio of the two speeds. The convex combination $\theta P_a+\lambda P_+$ has modulus at least $\min(|P_a|,|P_+|)\gtrsim_L R_N$. This proves~\eqref{eq:three-mark-prior-torsion} and the assertion about signs.

\vskip.2cm
\noindent{\bf 4.} \emph{The preceding change of torsion.}
By~\autoref{lem:lamantin-common-word} below the crossed mirrors give a reduced word. Indeed a geodesic crosses each separating mirror once. The word has more than four letters for large $N$ by~\eqref{eq:lamantin-point-range}. Before $2,3,2$ only wall $1$ is possible, since $3,2,3,2$ reduces to $2,3$. Before this $1$, wall $3$ is also impossible since it commutes with $1$. Thus the last five reflections are $2,1,2,3,2$.

The exit at $d$ was unmarked. By the torsion estimate after~\eqref{eq:last-shear-after} and by~\eqref{eq:three-mark-prior-torsion},
\be
 (1+\log(2+r_d))^{-1}\lesssim |T(l_a)|\lesssim_L N^{-1}.
\ee
Thus $\log(2+r_d)\gtrsim_L N$. Between this exit and $l_a$ only wall $1$ intervenes, protecting the torsion. Hence $T(r_d),T(l_h),T(l_a)$ agree up to rapidly decreasing errors in $N$. At $h$, $|E_h u_h|\lesssim_L1$. Indeed the incoming matrix is $r_1 U_0$, where $r_1$ reflects in wall $1$. The bound on $U_0 k'(\xi)$ in Step~{\bf 1} of~\autoref{prop:lamantin-return-cost} is preserved up to a constant by this fixed reflection. Use the transverse decomposition in~\autoref{prop:lamantin-point-affine} at $h$. By~\eqref{eq:three-restart-fields} the product of $u_h$ with $H+\vT_3$ is negligible. Here we may include the exceptions at $h$ at exponentially small cost by summing over its possible indices $k_h\gtrsim_L N$. Thus~\eqref{eq:three-source-terms} and~\eqref{eq:three-cancellations} give
\be
 P_a=\frac{(ST)(r_d)}2-u_h E_h\log|T(l_h)|+O_L(1).
\ee
Since $|P_a|\gtrsim_L R_N$, this proves~\eqref{eq:three-mark-previous-exit}.
\end{proof}

\paragraph{Relative size of the three torsion values.}
The first small exit also gives a one-sided comparison. With $t\in(1/2,1)$ the endpoint in~\eqref{eq:lamantin-return-angle}, write $T_a=T(l_a)$, $T_c=T(l_c)$ and $T_+=T(r_c)$. In the preceding corollary the unmarked exit at $d$ gives $|T(r_d)|>8e^{-\hstop(r_d)}$, whereas $|T_+|\leq8e^{-\hstop(r_c)}$. Since $T_a-T(r_d)$ is rapidly decreasing and the signs agree, for every fixed $m$ one has
\bse
\bel{eq:three-mark-torsion-endpoints}
 0<\frac{T_+}{T_a}\leq
 e^{\hstop(r_d)-\hstop(r_c)}+O_{L,m}(N^{-m})\leq1+O_{L,m}(N^{-m}).
\ee
The shear changes by a rapidly decreasing amount relative to $|S(l_a)|$ at these three observations, by~\eqref{eq:three-restart-fields} and the speed bound at $j$. Divide~\eqref{eq:three-mark-signed-cut} by $\gamma P_a^2$ and use $\gamma=2/(2-t)$ up to rapid errors. Step~{\bf 3} then gives the second comparison
\bel{eq:three-mark-torsion-ratios}
 \begin{aligned}
 \frac{T_+}{T_a}
 &=\frac t2+\frac{\mathcal D-D_{<a}+J_{<a}}{\gamma P_a^2}
       +O_L(R_N^{-1}),\\
 \frac{T_c}{T_a}
 &=\frac1{2t}+\lambda\,\frac{\mathcal D-D_{<a}+J_{<a}}{\gamma P_a^2}
       +O_L(R_N^{-1}).
 \end{aligned}
\ee
\ese
Indeed $T_c/T_a=\theta+\lambda T_+/T_a+O_L(R_N^{-1})$ and $\theta+\lambda t/2=1/(2t)$ up to rapid errors. Under~\eqref{eq:lamantin-fiber-deficit} the common correction in the first line is bounded below by $-\kappa_2/\gamma$, since $\mathcal D\gtrsim R_N^2$. The comparison is uniform even when one of the two speeds is small. It concerns a small outgoing torsion with a large protected shear. If $|P_+|=o_L(R_N)$, then~\eqref{eq:three-mark-wide} forces $D_{<a}\geq(\kappa/2)(R_N^2+P_a^2+J_{<a})$ for large $N$ wherever that estimate applies.
\par}

\section{Spatial derivatives of the wall coefficients at free times}
\label{sec:free-three}

We first compare the directions entering the differentiated wall integrals for $4\leq n\leq9$ with those that must be controlled separately for $n=3$. The results for $n\geq4$ are independent of the selection argument that follows.

We use one law on the initial data for all observation times. The estimates on stopped developments in Section~\ref{sec:three-probabilistic-bootstrap} allow us to count a loss of the derivative bounds before counting a small exit. The construction of a set of full Hausdorff dimension does not give the positive volume required for the passage to timelike observers in~\autoref{prop:liouville-surviving-centers}.

The probability bound for the return $2,3,2$ is reduced to an integral in Section~\ref{sec:entrance-measure}. For two trajectories with the same sequence of reflections we compare the first small exits in~\autoref{sec:three-compare}.
\subsection{Velocity increments and logarithmic derivatives at the first two walls}
\begin{proposition}[Directions absent from the spatial derivatives of the wall integral]\label{prop:drop-directions}
Under the reduced bootstrap hypotheses of~\autoref{prop:drop-signed-scalar}, without assuming~\eqref{eq:drop-signed-scalar}, let $4\leq n\leq9$ and $1\leq\gamma_{\rm b}<2$. Evaluate all the following quantities at $(l_i,x_*)$ in the incoming frame. One denotes by $\gamma_{\rm s}$ the growth exponent of the signed sum in the number of passages. For $\max(1,2\gamma_{\rm b}-2)\leq\gamma_{\rm s}\leq\gamma_{\rm b}$ consider the estimate
\be
 \max_A\Bigl|\sum_{i\leq j,\,A_i=A}u_i\ehat C_i\Bigr|\leq Cq_j^{\gamma_{\rm s}}
\ee
for every initial segment ending when the wall height first reaches $\hsub(l_j)/6$ after the entrance $l_j$. This estimate is equivalent to the following two bounds, each with right-hand side $Cq_j^{\gamma_{\rm s}}$.
\begin{enumerate}
\item For each wall, sum $C_i^2\ve_l f_i$ over its visits up to $j$, for each direction occurring in~\eqref{eq:spatial-impulse-operator}, with $f_i=-u_i/C_i$.
\item For each wall and each indicated component, one sums the following expressions over the same visits
\be
 \begin{aligned}
 &u_i\big(\ve_{n-1}\vT^1{}_{a n}-\ve_n\vT^1{}_{a(n-1)}\big),
     && A_i=1,\quad a\leq n-2,\\
 &u_i\sum_{k>m}\ve_k\vS_{m-1}{}^k,
     && A_i=m,\quad 2\leq m\leq n .
 \end{aligned}
\ee
\end{enumerate}
For $\gamma_{\rm s}=\gamma_{\rm b}$ the first bound holds on complete reflections. For wall $n$ the second sum vanishes. At an interrupted last passage only its incoming quotient occurs in the first bound.
\end{proposition}

\begin{proof}
\noindent{\bf 1.} \emph{The visible directions.}
At free times the changes of frame and their inverses have bounded total variation by the algebraic transfer and~\eqref{eq:weighted-entrances}. Thus summation by parts allows us to replace the fixed frame in the test by the respective incoming frames, in both directions. In a visible direction we have
\be
 u_i\ve_l C_i=C_i^2\ve_l f_i+C_i\ve_l u_i .
\ee
The second term costs a constant by~\autoref{lem:free-normal-jets}. For complete reflections the signed sum of the first terms is bounded by $Cq_j^{\gamma_{\rm b}}$ by the order-zero argument of~\autoref{lem:impulse-mixed}. Indeed the sums over the corresponding components telescope in~\eqref{eq:upper-transfer} up to summable algebraic increments and errors. The multipliers $C_i^2$ have bounded total variation on the visits to the same wall. The argument applies even if the last passage ends before the exit.

\vskip.2cm
\noindent{\bf 2.} \emph{Transport of the contraction in the momentum constraint.}
Let $M_j$ be the maximum of the absolute values of the fixed-frame sums in the statement over all walls and prefixes through $j$, with $M_0=0$. For $X=\ehat_l$,~\autoref{prop:single-wall-endpoints} and the differentiated Hamiltonian constraint give at a complete reflection
\bse
\be
 G(\vb,X\va)(r_i)-G(\vb,X\va)(l_i)
 =Xu_i-\frac{u_i}{C_i}XC_i+\Obig_{\nu_*}(\widetilde t_i^{-\nu_*}).
\ee
Indeed the reflected velocity pairs with $w_{A_i}$ to give $-u_i$. The flight term is $(r_i-l_i)G(\vb,X\vb)(l_i)$ and $\mu(l_i)=-u_i$ up to a rapidly decreasing error, also after one derivative. The inverse speed costs only a polynomial. The discarded terms remain summable by the estimates for free times and~\eqref{eq:finite-passage}. The same constraint controls the integral on each intervening Kasner interval and direct passage. By summation by parts with $C_i^{-1}$, using Step~{\bf 4} of~\autoref{lem:free-normal-jets}, we obtain
\be
 |G(\vb,X\va)(l_i)|\lesssim q_i+M_{i-1}.
\ee
\ese
Only earlier reflections occur on the right. The estimate holds also for $X=\ve_{m-1}(l_i)$ by the frame bound.

\vskip.2cm
\noindent{\bf 3.} \emph{The complementary directions.}
At a gravitational entrance the first component of the Jacobi identity for $\ve_a,\ve_{n-1},\ve_n$ expresses $2\ve_a C_i$ as the displayed torsion difference up to quadratic torsion terms. At a symmetry entrance the $(m-1)$-st momentum constraint~\eqref{Jdom} gives
\be
 2\ve_m C_i=-\sum_{k>m}\ve_k\vS_{m-1}{}^k
              -2G(\vb,\ve_{m-1}\va)+\Obig(q_i^{2\gamma_{\rm b}}).
\ee
Here the first derivative of $\vb$ costs $Cq_i$ by~\eqref{eq:velocity-free-input}. The products of shear and torsion cost $Cq_i^{2\gamma_{\rm b}}$ and the terms containing inactive potentials are rapidly decreasing by the polynomial bounds on the fixed orders. After multiplication by $|u_i|$ these quadratic errors sum to at most $Cq_j^{\gamma_{\rm s}}$. Indeed $|u_i|\lesssim \widetilde t_i^{-1/2}\lesssim q_i^{-3}$, so each costs at most $Cq_i^{\gamma_{\rm s}-1}$.

\vskip.2cm
\noindent{\bf 4.} \emph{Summation over the visits.}
The two bounds of the statement and Steps~{\bf 1}--{\bf 3} give
\be
 M_j\leq Cq_j^{\gamma_{\rm s}}+C\sum_{i\leq j}|u_i|M_{i-1}.
\ee
Since $\sum_i|u_i|$ is uniformly bounded by~\eqref{eq:weighted-entrances}, discrete Gronwall gives the desired bound. Conversely the same three identities give both bounds from $M_j\lesssim q_j^{\gamma_{\rm s}}$. The calculation at $l_j$ does not involve $r_j$.
\end{proof}

For $1\leq\gamma_{\rm b}\leq3/2$ we may take $\gamma_{\rm s}=1$. At this exponent the two tests are equivalent to~\eqref{eq:drop-signed-scalar} at a possibly smaller polynomial radius. In fact the estimate at $x_*$ follows by taking the zeroth term. Conversely the sums at order zero differ from their values at $x_*$ by a rapidly decreasing error on the prescribed shrinking balls. This follows from~\autoref{prop:rolling-spatial-fluctuations} and the second line of~\eqref{eq:velocity-shifts}. At $z(v_j)$ the full norm of $\ehat(u_i\ehat C_i)$ on $\Mcal_{v_j}$ is bounded by $C\widetilde t_i^{p_1}$ for a fixed $p_1$ by the same shifted estimates and~\eqref{eq:velocity-full-tail}. For $\ehat C_i$ without an additional derivative we use its fixed first derivative and split off one derivative in each term of order at least one. Thus at $(2+v_j)^{-L}z(v_j)$ with $L>p_1$, the sum over these orders is at most $Cq_j(2+v_j)^{p_1-L}$. The cutoff stays unchanged. For $\gamma_{\rm b}>1$ the free traces alone give $Cq_j^{\gamma_{\rm b}}$ in the first test, so their improvement to $Cq_j$ still requires an estimate.

We now turn to $n=3$.
\begin{lemma}[Cancellation between the velocity increments at walls $1$ and $2$]\label{lem:three-opposite-increments}
For the fixed spatial derivative $X$ above, one has on the successive entrance balls
\bse
\bel{eq:three-common-angular}
 \sum_{j\leq m}U_j\ell_j\big\|K_j-c_m(X)d(\va^\circ(l_j))\big\|_\infty
 \leq o_L(1)(1+\mathcal A(v)),
\ee
\bel{eq:three-opposite-cost}
 \sum_{j\leq m}U_j\ell_j\|D_j\|_\infty
 \leq o_L(1)\big((1+m)^2+\mathcal A(v)\big).
\ee
\ese
\end{lemma}

\begin{proof}
For $d_*=d$ or $d_*(z)=-z^1$, put $\epsilon_i=-d_*(w_{A_i})$ using the raised wall normal. At walls $1,2,3$ these values are $(1,1,0)$ and $(1,-1,0)$, respectively. Hence the displacement in Step~{\bf 1} of~\autoref{lem:three-common-angular} gives
\bel{eq:three-opposite-telescope}
 d_*(\va^\circ(l_j))-d_*(\va(t_0))
 =-\sum_{i<j}\epsilon_i(l_i-t_0)u_i+
   \Obig\Big(1+\sum_{i<j}(\widetilde t_i^{1/6}+\ell_i)\Big).
\ee
Here the error includes the switching heights, the logarithmic displacements and the free evolution. After multiplication by $c_m(X)$ the initial term costs $\Obig(1)$. Since $\sum_{j>i}U_j\ell_j\lesssim \widetilde t_i^{-1/2+\delta}\ell_i$, both the initial term and the error cost $o_L(1)$ after weighting and summation. The same change of summation order in~\eqref{eq:three-normal-angular} with $p=1$ proves~\eqref{eq:three-common-angular} and gives the corresponding estimate for $D_j$ with endpoint $-c_m(X)(\va^\circ)^1(l_j)$.

For this endpoint $6(\va^1)^2\leq\rho^2$ by the wall inequalities. The covector selecting the first component thus has bounded dual norm relative to $\va^{\text{unit}}$, so $|\vb^1|\lesssim Y/\rho$ by causality and $|(\va^\circ)^1(l_j)|\lesssim\sqrt{\widetilde t_j}$. The comparison before~\eqref{eq:position-passage} gives $c_1^j/L\lesssim\vbtot(l_j,x_*)\lesssim \widetilde t_j^{-1/2+\delta}$ for some $0<c_1<1$. Thus $\ell_j\lesssim\log L+j$ and the weighted endpoint costs $\Obig(m(\log L+m)/L)$, as required.
\end{proof}

\paragraph{Derivatives of the inverse wall coefficients at entry.}
For $A_j=1,2$ the sum of $X(E_i u_i)$ over the opposite wall is $(K_j-\sigma_jD_j)/2$. By~\eqref{eq:three-opposite-cost}, the term with $D_j$ can be absorbed in the quadratic estimate. To keep the denominators at their own entrances we now apply~\eqref{eq:three-normal-angular} before summing. We write $\mathcal D_i=\mathcal D_{A_i,l_i}$ and use the projection $\pi_j$ and the product $\mathcal P_{ji}$ of algebraic transfers over $i<k<j$ from Step~{\bf 4} of~\autoref{thm:cusp-closure}. We collect the terms involving derivatives of $1/C_i$ in the sum
\bel{eq:three-direct-angular}
\begin{aligned}
 \mathcal I_{j,X}
 &=-\sum_{\substack{i<j\\ A_i+A_j=3}}
 \frac{X(u_i E_i\log|C_i|)+c_m(X)(l_i-t_0)u_i+(E_i u_i-u_i E_i\log|C_i|)X\log|C_i|}{2C_i}\\
 &\quad-\sum_{i<j}u_i\,\pi_j(\mathcal P_{ji}-\Id)\,X\big(\mathcal D_i(C_i^{-1})\big).
\end{aligned}
\ee
The first sum vanishes at wall $3$. In the second, each term contains at least one intervening algebraic transfer.

\paragraph{Two consecutive reflections.}
For successive visits to $1,2$ in either order, we distinguish the logarithmic derivatives of the product and of the ratio. At $l_{i+1}$ we set $P_+=E_{i+1}\log|ST|$ and $P_-=E_{i+1}\log|S/T|$. On this ball the active coefficient at $i$ and the field $\ve_3$ are preserved up to the next entrance, to rapidly decreasing accuracy. Thus both denominators are controlled by the active wall bounds at their respective entrances. Including one fixed derivative, we obtain to the same accuracy
\bse
\bel{eq:three-pair-both}
\begin{aligned}
 2(u_i E_i\log|C_i|+u_{i+1} E_{i+1}\log|C_{i+1}|)&=(u_i+u_{i+1})P_+
                   -\sigma_i(u_i-u_{i+1})P_-,\\
 2\sigma_i(u_i E_i\log|C_i|-u_{i+1} E_{i+1}\log|C_{i+1}|)&=\sigma_i(u_i-u_{i+1})P_+
                   -(u_i+u_{i+1})P_- .
\end{aligned}
\ee
On an uninterrupted alternation $a\leq i\leq b$, taking each norm on $\Mcal_{l_{i+1}}$, we obtain
\bel{eq:three-pair-variation}
 \sum_{i=a}^{b-1}\|u_{i+1}-u_i\|_\infty\lesssim U_a,\qquad
 \sum_{i=a}^{b-1}\|X(u_{i+1}-u_i)\|_\infty\lesssim L U_a+L^{-1/2}.
\ee
\ese
Indeed, the reflection law gives $u_{i+1}-u_i=(\vb^1+\vb^2)(l_i)$ up to rapidly decreasing errors. Both reflections preserve this last component, which is nonnegative by causality. At $x_*$ its $X$ derivative at $l_i$ differs from its value at $l_b$ by a rapidly decreasing error in $\widetilde t_i$, by summing the errors \emph{from $i$ onwards} using~\eqref{eq:position-count}. The sum of absolute differences of $Xu_i$ is therefore bounded by $|Xu_b-Xu_a|$ up to summable errors. We apply~\autoref{lem:three-longitudinal} and use the exponentially small spatial oscillations on the shrinking balls. Since $u_i<0$, telescoping gives the first estimate, using $U_a\gtrsim \widetilde t_a^{-5/6}$ to absorb the errors.

The first line of~\eqref{eq:three-pair-both} benefits from~\eqref{eq:three-pair-variation} in front of $P_-$. The second line contains the sum of the speeds instead. For $i+1<j$ with $A_j=1,2$, subtracting $\sigma_j$ times the second line from the first selects $4u_k E_k\log|C_k|$, where $k$ is the visit to the opposite wall. Thus cancellation in the first line alone does not control~\eqref{eq:three-direct-angular}.

\begin{lemma}[Cancellation between successive visits to the opposite wall]\label{lem:three-return-pair}
In~\autoref{prop:three-short} let $i<h$ be consecutive indices selected in~\eqref{eq:three-recent}. Write $\partial=\overline E_j/2$ and set
\bel{eq:three-return-data}
 x=C_i,\quad a=C_{A_j}(l_i),\quad p=u_i,\quad
 q=\sum_{\substack{i<k<h\\ A_k=A_j}}u_k,\quad
 v=\mathbf 1_{\{A_i=2\}}\sum_{\substack{i<k<h\\ A_k=3}}u_k .
\ee
If the sum for $q$ is nonempty, one defines $y_*=a+\partial(p/x)$, $z_*=x+\partial(q/y_*)$ and
\bse
\bel{eq:three-return-factors}
 H=x^2a+x\partial p-p\partial x,\qquad
 K=(H+x\partial q+2q\partial x)H-qx\partial H .
\ee
One may then combine the two summands before applying $\partial$ by the rule
\bel{eq:three-return-pair}
 \frac{p}{x}+\frac{u_h}{C_h}
 \quad\longmapsto\quad
 \frac{\big(2q(xa+\partial p)+p\partial q\big)H-pq\partial H}{K}+\frac{v}{z_*},
 \qquad \|K^{-1}\|_j\lesssim\ell_j^6 .
\ee
\ese
If $q$ is an empty sum, the replacement is $v/x$. For any disjoint pairs, the total error in $\ell_j\|\cdot\|_{j,+}$ after applying $\partial$ is $o_L((1+j)^{-1})$.
\end{lemma}

\begin{proof}
\noindent{\bf 1.} \emph{The reflection law.}
By~\eqref{wA-concrete-walls}, the off-diagonal pairings of $w_1,w_2,w_3$ for the pairs $(1,2),(1,3),(2,3)$ are $-2,0,-1$, respectively. The reflection at $i$ reverses $p$. There are at most three intervening reflections. Between two visits to wall $1$, the interchanges at $2,3$ remove an inversion of the three velocity components at each step. Between two visits to wall $2$, the reflections at $1,3$ commute and each can occur at most once. These sign arguments apply on any four successive passages. Indeed the times are polynomially comparable by~\eqref{eq:position-passage} and the negative incoming speeds have magnitude $\gtrsim \widetilde t_k^{-5/6}$, larger than the errors. Thus $u_h=2q-p+v$ up to a rapidly decreasing error in $\widetilde t_i$, and only $2,3,2$ has $q$ empty.

\vskip.2cm
\noindent{\bf 2.} \emph{Cancellation before differentiation.}
For $q$ nonempty, we first omit the algebraic increments and freeze the field as in~\eqref{eq:three-recent}. This gives $y_*$ at every intervening visit to wall $A_j$ and $z_*$ at the return. Then $H=x^2y_*$ and $K=x^3y_*^2z_*$. The identity
\be
 pK+(2q-p)H^2=x\bigl((2q(xa+\partial p)+p\partial q)H-pq\partial H\bigr)
\ee
cancels the factor $x$ in the denominator of $p/x+(2q-p)/z_*$. The contribution $v/z_*$ of wall $3$ remains separate. Also $\partial H=2xa\partial x+x^2\partial a+x\partial^2p-p\partial^2 x$, since the two mixed products cancel. If $q$ is empty, the coefficient stays equal to $x$ in this calculation.

\vskip.2cm
\noindent{\bf 3.} \emph{The errors on the observation ball.}
We write $\|\cdot\|_R$ for the norm at radius $R$ on $\Mcal_{l_j}$. For $i\leq k<h$, the error in the projected increment at $R_k^+$ from Step~{\bf 1} of~\autoref{prop:three-short} is at most
\bel{eq:three-return-defect}
 C \widetilde t_i^{-1/2+\delta}(1+i)^{s_*+2}\ell_i^{\kappa_0}
\ee
for a fixed $\kappa_0$. Indeed the algebraic term costs $C\|f_k\|_k\|F(l_k)\|_k$ and freezing the field costs $C \widetilde t_k^{-1/2+\delta}\ell_k^2$ times the norm of $\ehat f_k$ at $R_k^+$. Here $k\leq i+3$ and $\ell_j\lesssim\ell_i$.

At each intervening visit $k$ to $A_j$, the same bound holds for $\|C_k-y_*\|_{R_k}$, since the spatial increments in this component vanish after $i$. Thus $\|y_*^{-1}\|_{R_k}\lesssim\ell_i$ by the geometric series for $1/y_*$ about $C_k$ and the bound on $C_k^{-1}$. In replacing $\partial(u_k/C_k)$ by $\partial(u_k/y_*)$ we take the derivative from $R_k$ to $R_k^+$. Its cost is at most $C\sqrt{\widetilde t_k}(1+i)^{s_*+1}\ell_i$, and $\|u_k\|_{R_k}\lesssim \widetilde t_k^{-1/2}$. With $z_*=x$ if $q$ is empty, we sum these errors and~\eqref{eq:three-return-defect} to obtain
\be
 \|C_h-z_*\|_{R_h}\lesssim \widetilde t_i^{-1/2+\delta}(1+i)^{2s_*+3}\ell_i^{\kappa_0} ,
\ee
increasing $\kappa_0$ as needed. This justifies inversion of $z_*$ at $R_h$ and gives the stated bound on $K^{-1}$.

Finally we use $u_h$ itself in $u_h(C_h^{-1}-z_*^{-1})$. Its norm $\Obig(\widetilde t_h^{-1/2})$ cancels the time factor for the outer derivative from $R_h$ to $R_h^+$. The velocity error in Step~{\bf 1} is rapidly decreasing even in this norm by Step~{\bf 1} of~\autoref{prop:three-short}. For terms with at least one spatial derivative we gain $R_j/R_h^+\leq 2(1+h)/(1+j)$. Thus, including $\ell_j$, the error for one pair is at most
\be
 \frac{C}{1+j}\,\widetilde t_i^{-1/2+\delta}(1+i)^{3s_*+5}\ell_i^{\kappa_0} .
\ee
The sum has the required bound by~\eqref{eq:position-count}, since $(3s_*+7)\delta<1/2$ by~\eqref{eq:three-index-choices}.
\end{proof}

\paragraph{The highest derivative after two visits.}
The cancellation in~\eqref{eq:three-return-pair} does not remove the highest derivative. When the sum defining $q$ in~\eqref{eq:three-return-data} is nonempty, the coefficient of $\partial^2 x$ in $z_*$ is $pq/(x^2y_*^2)$. With $a,p,q,v$ fixed, the coefficient of $\partial^3x$ in $\partial(p/x+(2q-p+v)/z_*)$ is therefore
\bel{eq:three-return-symbol}
 -\frac{p q(2q-p+v)}{x^2 y_*^2 z_*^2}.
\ee
 We return in~\autoref{subsec:three-earlier-products} to the terms in which all derivatives fall on a single factor. The small normal velocities at the entrances where the number of derivatives increases allow us to sum these terms.

\paragraph{The sharper bounds at free times.}
Before a first loss in~\autoref{prop:three-short},~\eqref{eq:three-recent-shifts} gives $\|\ehat C_i\|\lesssim(1+i)\sqrt{\widetilde t_i}$ and $\|\ehat\ehat C_i\|\lesssim(1+i)^2\widetilde t_i\ell_i$. Thus~\eqref{eq:three-weak-input} holds and~\eqref{eq:three-weak-cost} improves to
\bel{eq:three-f-shifts}
 \|\ehat f_i\|\lesssim(1+i)\ell_i^2,\qquad
 \|\ehat\ehat f_i\|\lesssim\sqrt{\widetilde t_i}(1+i)^2\ell_i^3 .
\ee
This gives~\eqref{eq:three-zero-target} and $\|\ehat F\|\lesssim \widetilde v^{1/2+3\delta}(\log v)^4$ at free times. On an infinite development either polynomial amplitude suffices for~\autoref{prop:basic-bounds-frame}, since~\eqref{eq:common-switching} gives rapid decay of the relative error and $\fsub(y)\gtrsim\sqrt y$. Together with~\autoref{thm:rolling-inextendibility} this gives convergence of the frame in the coordinates transported by the normal flow.\par

\paragraph{Number of spatial derivatives needed at entry.}
For the logarithmic thickness in~\eqref{eq:single-ridge-law}, the two tests~\eqref{eq:three-weak-input} and~\eqref{eq:three-weak-var} can both be checked at $x_*$ through
\bel{eq:three-check-order}
 k\leq \big\lceil C_*\ell_i^{1+\beta/2}\big\rceil
\ee
in their respective Gevrey sums, for a sufficiently large fixed $C_*$. The two displayed derivatives in~\eqref{eq:three-weak-input} are taken before truncation. For the variation $C_*$ may depend on $L$.

Indeed $\vatot/\rho\lesssim\ell_i^{\beta/2}$ by~\autoref{lem:position-growth}. In the proof of~\autoref{lem:last-window}, the final weight exponent is at least $c\ell_i^{-\beta/2}$. The same weighted sum therefore gives decay by any \emph{fixed} power of $\widetilde t_i$ above~\eqref{eq:three-check-order} by taking $C_*$ large enough. This applies also to the two derivatives of $\log|C_i|$. To see this, weight the sum of $C_i$ by $\exp(\theta\min(k,J(l_i)))$ as in that proof. Fixed shifts cost a polynomial up to the old cutoff and~\eqref{eq:velocity-full-tail} absorbs $\exp(C\ell_i^2)$ above it. Interpolation with the unweighted positive sum $\Obig(z(l_i)\widetilde t_i^p)$ makes the weighted positive sum $o(\ell_i^{-1})$ after decreasing $\theta$ by a fixed factor. The geometric series for the inverse and the product rule now give a polynomial weighted bound for each logarithmic derivative.

For the variation the count in~\autoref{cor:logarithmic-bounce-count} gives at most $C\ell_i^{1+\beta/2}$ passages and free dyadic pieces. The proof of~\eqref{eq:position-coarse-variation} therefore costs at most $C_L\varepsilon\exp(C_L\ell_i^{2+\beta/2})$. The gain $\widetilde t_i^{-k}$ absorbs this above~\eqref{eq:three-check-order}. Finally the change from $x_*$ to the ball below this order costs a polynomial times $\exp(-c_1\widetilde t_i^{1/6}+C_L\ell_i^{2+\beta/2})$, with the additional factor $\varepsilon$ for the variation. Indeed we take one more spatial derivative, use the bootstrap norms and integrate over the radius~\eqref{eq:prescribed-spatial-radius}. We may keep the full tests on any bounded initial interval.\par

\paragraph{A common test on the reference line.}
In particular it suffices to control the following derivatives at $x_*$ for all $k$ in~\eqref{eq:three-check-order}, including zero, with $\gamma_1$ fixed, $0<\gamma_2\leq p-\alpha$ and $D'>\gamma_2$
\bel{eq:three-point-list}
 \frac{\bigl|\ehat^k\ehat\log|C_i|\bigr|}{(k!)^s}\lesssim \widetilde t_i^{\alpha+\gamma_2k},
 \qquad
 \frac{|\ehat^k C_i'|}{(k!)^s}\lesssim_L\varepsilon \widetilde t_i^{\gamma_1+\gamma_2k}.
\ee
Here the bars around a list mean the sum over its components. Indeed the ratios $\widetilde t_i^{\gamma_2-D_0}$ and $\widetilde t_i^{\gamma_2-D'}$ are small. For the second derivative in~\eqref{eq:three-weak-input} we use the first estimate at $k+1$, gaining the summable factor $(k+1)^s \widetilde t_i^{(\gamma_2-D_0)k}$ after extracting $\widetilde t_i^{\alpha+\gamma_2}\leq \widetilde t_i^p$. We increase $C_*$ once to include the last shift. In particular only the first spatial derivative has a growth exponent constrained by the accumulation at free times.\par

\paragraph{Projected derivatives on a completed passage.}
There is a direct estimate for some of the first derivatives in this test. Use the logarithmic thickness and the original bootstrap free bound~\eqref{eq:three-zero-target} at both ends of a completed bounce. Then for a fixed $M$, uniformly in the number of earlier passages,
\bel{eq:three-completed-direction}
 \|\mathcal D_{A_i,l_i}\log|C_i|\|_{G^\infty_{s,z(l_i)}}
 \lesssim \sqrt{\widetilde t_i}\,\ell_i^M .
\ee
At walls $1$ and $2$ this includes the direction $\ve_3(l_i)$ which enters the other coefficient. To see this, write $\mathcal D_i=\mathcal D_{A_i,l_i}$. At the exit, with the norm taken on the exit ball at its own radius,~\eqref{eq:upper-transfer} gives
\be
 f_i\mathcal D_i\log|C_i|
 = e^{f_i L_i}F(l_i)-F(r_i)-C_i^{-1}\mathcal D_i u_i
   +\mathcal R_i .
\ee
Here the remainder includes the error of replacing the complete primitive by $f_i$. Both values of $F$ cost only a power of $\ell_i$ by~\autoref{cor:logarithmic-bounce-count}, since their positive orders are small and $2+r_i$ is polynomial in $\widetilde t_i$. The velocity bounds of Step~{\bf 1} of~\autoref{prop:three-weak-transfer} and~\eqref{eq:three-log-speed} give the estimate at the exit radius by division by $f_i$.

To return to the entrance radius, pair the position formula in~\autoref{prop:single-wall-endpoints} with $w_{A_i}$. The two endpoint heights and the logarithmic displacement give
\be
 (r_i-l_i)|u_i|\lesssim (2+r_i)^{1/6}+\ell_i,\qquad
 r_i-l_i\lesssim \widetilde t_i^{2/3}\ell_i^{3\beta/2}.
\ee
Indeed the first inequality and~\eqref{eq:three-log-speed} first give $2+r_i\leq2\widetilde t_i$ for large $L$, and substitution gives the second. Hence $(z(l_i)/z(r_i))^k=1+o_L(1)$ uniformly through~\eqref{eq:three-check-order}. The comparison through $x_*$ and the tail argument above apply to this product as well. Indeed each factor, including the frame coefficients, has a polynomial bound with the exponential weights used for~\eqref{eq:three-check-order}, and the product inequality keeps the same weight. This proves~\eqref{eq:three-completed-direction}. We use this estimate only for passages whose free exit bound is already available.\par
\begin{corollary}[Entrance criterion using the third frame direction]\label{cor:three-direction-count}
In~\autoref{prop:three-block-entrances}, let $D_i\leq\widetilde t_i<2D_i$ with $D_i$ a power of $2$. Write $n_{D_i}(l_i)$ for the number of entrances in this interval up to and including $l_i$. With $\Omega$ and $Y$ as in~\eqref{eq:three-angle-flight}, one may replace~\eqref{eq:three-local-count} by
\bel{eq:three-direction-count}
 \max_{l_i\leq v}
 \frac{n_{D_i}(l_i)\sqrt{\zeta_i}}{\sqrt{1+\zeta_i\mathcal V(D_i)}}\leq c,
 \qquad
 \zeta_i=\frac{\Omega_{E_i}^2}{2Y}(l_i,x_*) .
\ee
In particular, for the logarithmic thickness in~\eqref{eq:single-ridge-law} with $\beta>0$ and any fixed $\nu\geq1$, the conclusions hold throughout the range
\bel{eq:three-direction-time}
 (\log v)^{\beta/2}\max\Bigl(L^{-\nu},
   \max_{k,l}|G(\ehat_k\vb,\ehat_l\vb)(t_0,x_*)|^{1/2}\Bigr)\leq c'
\ee
for $c'$ sufficiently small and $L$ sufficiently large.
\end{corollary}

\begin{proof}
\noindent{\bf 1.} \emph{Comparison with the direction at the last entrance.}
Fix an arbitrary last entrance $m$. In each occupied interval up to $l_m$, take its last index $i\leq m$. It is enough to compare the two angular derivatives at these indices. Step~{\bf 3} of~\autoref{lem:three-common-angular} gives
\be
 |\zeta_m-\zeta_i|\lesssim \widetilde t_i^{-1/2+\delta}\ell_i/L .
\ee
Indeed at a free time $2G(E_i\vb,E_i\vb)$ equals $\Omega_{E_i}^2$ up to a rapidly decreasing error. In the fixed frame the pairings change only by the differentiated reflection errors. The pairings themselves are $O(L^{-1})$. The changes of the two factors $E_i$ and of $Y$ cost at most $C\sum_{h=i}^{m-1}\ell_h U_h\lesssim\widetilde t_i^{-1/2+\delta}\ell_i$ in total.

For every $V\geq0$ the derivative of $x\mapsto x/\sqrt{1+Vx^2}$ is $(1+Vx^2)^{-3/2}\leq1$ on $x\geq0$. Thus replacing $\sqrt{\zeta_i}$ by $\sqrt{\zeta_m}$ in the quotient costs at most
\be
 n_{D_i}(l_i)\sqrt{|\zeta_m-\zeta_i|}
 \lesssim D_i^{-1/4+3\delta/2}\sqrt{(\log D_i)/L}=o_L(1).
\ee
Consequently Step~{\bf 1} of~\autoref{prop:three-block-entrances} gives the same comparison of consecutive values of $\Gamma$ with $\zeta=\zeta_m$. The sum of $d_i$ on each interval in Step~{\bf 2} is still $O_{\omega_*}(c)+o_L(1)$, as required also in Steps~{\bf 5} and~{\bf 9}. In Step~{\bf 7} the factor $\sqrt{\zeta_m}\,(1+n_{D/2}+n_D)$ is bounded by $C(c+o_L(1))\Gamma(D)$ by monotonicity of $\Gamma$, counting only the entrances already reached. The estimate $L\xi_L^2\lesssim1$ for the other directions remains unchanged. This proves the first assertion, including the last partial integral in Step~{\bf 8}.

\vskip.2cm
\noindent{\bf 2.} \emph{The initial pairing.}
Freeze the components of $E_i(x_*)$ in the fixed frame. For this fixed field the pairing at $l_i$ differs from its value at $(t_0,x_*)$ by $o(L^{-2\nu})$, uniformly in $i$. Indeed the first derivative obeys the reflection law of Step~{\bf 2} of~\autoref{lem:three-longitudinal}, and summing the errors of arbitrarily high decay uses only~\eqref{eq:position-count}. By boundedness of the frame components, $\sqrt{\zeta_i}$ is therefore bounded by a constant times the maximum in~\eqref{eq:three-direction-time}. Using $n_D\lesssim({\log D})^{\beta/2}$ from the proof of~\autoref{cor:logarithmic-bounce-count} and bounding the denominator from below by one proves~\eqref{eq:three-direction-count} on this range.
\end{proof}
\par

\begin{proposition}[First derivatives at entry beyond the range of the count estimate]\label{prop:three-first-range}
In the setting of~\autoref{subsec:three-quadratic}, use the logarithmic thickness with any fixed $\beta>0$. On a provisional interval with the free bounds~\eqref{eq:three-zero-target}, one has~\eqref{eq:three-entry-numerator} for $j<i_*$ and, if $i_*<+\infty$, for
\bel{eq:three-first-extension}
 0\leq j-i_*\leq c_1\log\ell_j .
\ee
Here $c_1>0$ is sufficiently small. For any order of visits to the three walls one has the same estimate throughout the larger range
\bel{eq:three-first-alternation}
 (j-i_*+1)\log\ell_j\leq c_2\log l_j
\ee
for some $c_2>0$. In each case the left-hand side of~\eqref{eq:three-entry-numerator} is $o_L(\hder(l_j))$ uniformly up to the last observed entrance.
\end{proposition}
For logarithmic thickness, $(t/\hcomp(t))(\deltab t/\fsub(\deltab t))\asymp(2+t)^{5/6}$. The first derivative costs $(2+t)^{1/2}$ up to logarithmic factors and the loss on the last sequence of entrances. We compare this loss with the ratio of the two scales.

\begin{proof}
\noindent{\bf 1.} \emph{The orders to be checked at the center.}
Set $D=\widetilde t_j$, $y_j=\va_{\rm tot}^{\text{unit}}(l_j,x_*)$ and $z_j=z(l_j)$. For every fixed $N>0$ we have, at \emph{every} entrance, with $J_j^*=\lceil C_N(1+y_j)\ell_j\rceil$,
\bse
\bel{eq:three-entry-central}
 \|\ehat C_j\|_{G^\infty_{s,z_j|K_j-2}(\Mcal_{l_j})}
 \leq \sum_{k=0}^{J_j^*}\frac{z_j^k}{(k!)^s}
       |\ehat^k\ehat C_j(l_j,x_*)|+O_N(D^{-N}).
\ee
We sum the absolute values over the ordered derivatives. Indeed the proof of~\autoref{lem:last-window} leaves an exponential weight with exponent at least $c/(1+y_j)$ per order up to $J(l_j)$. Moving one derivative outside the sum costs at most $K_j^s/z_j$, a polynomial. Since $J_j^*\leq J(l_j)$ at late times, the weight absorbs this polynomial and the required power $D^N$ for large enough $C_N$. Here $y_j\lesssim\ell_j^{\beta/2}$, so $J_j^*+2\leq K_j-1$ for large $L$. For the remaining orders we integrate one more derivative over the ball. By~\eqref{eq:velocity-shifts} the error is bounded by
\be
 C r(l_j)\sum_{0\leq k\leq J_j^*}[\ehat^2 C_j]_{k,z_j}
 \lesssim r(l_j)D^{p'}=O_N(D^{-N})
\ee
\ese
by~\eqref{eq:prescribed-spatial-radius}. This step uses the second shift already available on the provisional interval.

\vskip.2cm
\noindent{\bf 2.} \emph{The first derivative.}
For $j<i_*$ use~\eqref{eq:three-block-jets}. The free bound and~\autoref{cor:logarithmic-bounce-count} bound $|C_j|$ by a fixed power of $\ell_j$. Its positive orders cost $O(z_jD^p)$ by~\eqref{eq:velocity-shifts}. Multiplication by $C_j$ in $\ehat C_j=C_j\ehat\log|C_j|$ thus gives a bound $C\sqrt{D/L}\,\ell_j^M$ for some fixed $M$.

If $i_*<+\infty$, the proof of~\autoref{prop:three-block-entrances} gives the bounds on the earlier logarithms required by~\autoref{lem:three-last-extension} below, by restriction of the weights as explained before the proof of that lemma. The lemma gives the estimate on~\eqref{eq:three-first-extension}. For~\eqref{eq:three-first-alternation} we apply~\autoref{prop:three-through-three} below with $i=i_*$. Its proof uses the earlier logarithms and the provisional bounds, independently of the present proposition. For fixed $0<\eta<1/64$ we take $\tau=\eta$ there and choose $c_2$ accordingly. The positive orders of $\log|C_j|$ are bounded at radius $D^{-1/2-\eta}$ through $J_j^*+1\leq\lceil\ell_j^{2+\beta/2}\rceil$, also in the weaker norm of order $s_*$. At order $k$ of the first derivative the comparison of weights costs at most
\be
 D^{1/2+\eta}(k+1)^{s_*}
 \bigl(z_j D^{1/2+\eta}(J_j^*+1)^{s_*-s}\bigr)^k .
\ee
The factor after $D^{1/2+\eta}$ is uniformly bounded since $J_j^*$ grows at most logarithmically to a fixed power and $D_0>1/2+\eta$. Multiplication by $C_j$ and~\eqref{eq:three-entry-central} give $C D^{1/2+\eta}\ell_j^M$. By~\eqref{eq:inverse-radius-factor} with logarithmic thickness, $\hder(l_j)\gtrsim D^{5/6}$, which proves the strict improvement without using the exit at $j$.
\end{proof}

\paragraph{The size of the first derivatives at entrance.}
For the first test alone, one directional derivative in the sup-norm suffices at each completed reflection. For any fixed $\epsilon>0$ the following two bounds suffice
\bse
\bel{eq:three-pair-small}
 \|\ve_{d_i}(l_i) C_i\|_{L^\infty(\Mcal_{l_i})}\lesssim\widetilde t_i^{1-\epsilon},
 \qquad d_i=2\ \text{at wall }1,\quad d_i=1\ \text{at walls }2,3,
\ee
\bel{eq:three-pair-all}
 \|\ehat C_i\|_{G^\infty_{s,z(l_i)|K_i-2}(\Mcal_{l_i})}
 \lesssim\widetilde t_i^{4/3-\epsilon}.
\ee
\ese
Indeed, the absolute contribution of~\eqref{eq:three-pair-small} is bounded by $C\sum_i\ell_i^3 U_i\mathfrak b_i\widetilde t_i^{1-\epsilon}=o_L(1)$. This bound is needed only if a later wall in the corresponding pair has been reached. In~\eqref{eq:three-pair-all} the exponent comes from the factor $\widetilde t_i^{-1/2}$ in~\eqref{eq:three-entry-log-first} and the lower bound $\hder(v)\gtrsim(2+v)^{5/6}$. In fact geometric expansion gives $\Lambda_{i,1}\lesssim\ell_i\widetilde t_i^{4/3-\epsilon}$, so the second test follows by~\autoref{cor:logarithmic-bounce-count}. This last estimate includes the current entrance. On an alternation of walls $1$ and $2$ only~\eqref{eq:three-pair-shear} receives a contribution from two visits within that alternation. Neither scalar sum requires the derivative of the current wall integral.
For $\beta>2$ one can also keep the exact condition on the time dependence in place of~\eqref{eq:three-pair-all}. With the dyadic sets $\mathcal J_D$ of~\autoref{prop:three-block-entrances} and the norm of~\eqref{eq:three-pair-all}, the second test of~\eqref{eq:three-profile-budgets} is equivalent to
\bel{eq:three-profile-dyadic}
 \sup_D\frac{{\log D}}{\sqrt D\,\deltab\hder(l_{i_D})}
 \sum_{i\in\mathcal J_D}
 \frac{\|\ehat C_i\|}{|C_i(x_*)|}=o_L(1),
\ee
where $i_D$ is the first index in the block and empty blocks are omitted. Indeed $\hder(v)\asymp D^{5/6}$ throughout the block by~\eqref{eq:inverse-radius-factor}, since $1+\beta/2<\beta$. With $\Lambda_{i,1}$ in the sum, necessity follows by taking $v$ at the last entrance of the block. Conversely the earlier blocks contribute a bounded multiple of the supremum since $\sum_{B\le D}(B/D)^{5/6}({\log D})/({\log B})$ is bounded over powers of two. The initial term $\sqrt{2+v}$ is negligible in this comparison.

Finally either estimate bounds each of its summands by $C\sqrt D\,\deltab\hder(l_{i_D})$. Multiplication by $z(l_i)$ makes this $o_L(1)$. Applied to $\Lambda_{i,1}$, this bounds the positive orders of $\log|C_i|$ through $K_i-1$ and exponentiation gives $\|C_i\|\lesssim|C_i(x_*)|$. Applied to the quotient in~\eqref{eq:three-profile-dyadic}, it gives the inverse estimate by geometric expansion. In both arguments the spatial oscillation of $C_i$ is negligible relative to $|C_i(x_*)|$ by the polynomial derivative bound and~\eqref{eq:prescribed-spatial-radius}. The product rule thus gives both implications. The two signed sums and~\eqref{eq:three-profile-dyadic} remain to be controlled on unrestricted histories.
\par

\subsection{The logarithms of the active coefficients}
Use $S=\vS_1{}^2$, $T=\vT^1{}_{23}$, $E=\ve_3(l_i)$, $H=\vT^1{}_{13}-\vT^2{}_{23}$ and $V=\vT^2{}_{13}$. We estimate $S,T$ themselves in $L^\infty$. Where the respective coefficients do not vanish we write $\sigma=\log|S|$, $\tau=\log|T|$ and estimate their positive orders. In particular $E^2\tau=E^2T/T-(ET/T)^2$. Throughout this calculation the times are fixed under spatial differentiation. At a complete reflection,~\eqref{eq:upper-transfer} gives, with all right-hand sides evaluated at entry except the errors,
\bse
\bel{eq:log-transfer-one}
 \Delta_i S=\frac{2}{T}\bigl(Eu_i-u_i E\tau+u_i(H+\vT_3)\bigr)+\mathcal R_{S,i}
 \qquad(A_i=1),
\ee
\bel{eq:log-transfer-two}
 \Delta_i T=\frac{2}{S}\bigl(Eu_i-u_i E\sigma-u_iH\bigr)
             -\frac{4u_i^2 V}{S^2}+\mathcal R_{T,i}
 \qquad(A_i=2).
\ee
\ese
Indeed the differentiated integral is $-EI$ with $I=-2u_i/T$ or $-2u_i/S$. At wall $2$ integration of $H$ also gives $-I^2V$. This is the sign convention of~\eqref{eq:three-transfer-table}. For a varying field the extra term in $\Delta_i(\ve_3\vb)$ is $(\Delta_i\ve_3)\vb(v_i)$. At wall $3$ the change of $S$ is $-I\vS_1{}^3$ up to the error, and the new field is $E+I\ve_2$ up to the error. On a truncated passage we keep the observed integral $I_i(v_i)$ in~\eqref{eq:upper-transfer}. We keep the errors in the norm being estimated, since the transfer table only estimates them through one derivative.

At wall $1$ only $T$ is bounded away from zero by the active wall condition. Where both traces of $S$ are nonzero, $\Delta_i\sigma=\log|1+\Delta_i S/S|$. The coefficient of $E\tau$ in the relative increment is $-2u_i/(ST)$. The corresponding formula at wall $2$ interchanges $S$ and $T$. To allow a zero of the incoming passive coefficient, we first estimate its outgoing value and take its logarithm only where a lower bound is available. If both logarithms exist, their sum and difference are $\log|ST|$ and $\log|S/T|$, respectively.

\begin{lemma}[One spatial derivative in a truncated Gevrey sum]\label{lem:st-radius-shift}
On the same spatial ball, for $0<r<R$, $m=K-1\geq1$ and $s>1$, with the frame fixed as in~\eqref{eq:rolling-pointwise-sum}, one has
\bel{eq:st-radius-shift}
\begin{aligned}
 |c\ehat g|_{r,m,+}
 &\leq \|c\|_\infty\frac{K^{s-1}}{R-r}\bigl(|g|_{R,m,+}-|g|_{r,m,+}\bigr)
     +\|c\|_\infty[\ehat g]_{m,r}\\
 &\quad+\|\ehat c\|_{G^\infty_{s,r|m-1}}\sum_{h=1}^m h[g]_{h,r}.
\end{aligned}
\ee
The term of order zero is bounded by $\|c\|_\infty[g]_{1,R}/R$. The last derivative in $[\ehat g]_{m,r}$ has order $K$.
\end{lemma}
Here $R$ and $r$ are Gevrey radii on the same spatial ball. A derivative on $c$ has a different cost from a derivative on $g$.

\begin{proof}
\noindent{\bf 1.} \emph{No derivative on the coefficient.}
For $h=k+1\leq m$ the contribution without $c$ is bounded by
\bse
\be
 \frac{h^s}{R}(r/R)^{h-1}[g]_{h,R}
 \leq\frac{K^{s-1}}{R-r}\bigl(1-(r/R)^h\bigr)[g]_{h,R}.
\ee
We used $h(r/R)^{h-1}\leq\sum_{j=0}^{h-1}(r/R)^j$. The term $k=m$ is kept separately.

\vskip.2cm
\noindent{\bf 2.} \emph{At least one derivative on the coefficient.}
If $l\geq1$ derivatives fall on $c$, put $h=k-l+1$. The ordered product rule and the triangle inequality for the square sum give the multiplier of $[\ehat c]_{l-1,r}[g]_{h,r}$ as
\be
 \binom{k}{l}^{1-s}(h/l)^s\leq h/l\leq h ,
\ee
\ese
since $\binom{h+l-1}{l}\geq h/l$. Summing first over $l$ proves~\eqref{eq:st-radius-shift}.
\end{proof}

\paragraph{The incoming and outgoing radii.}
We apply~\autoref{lem:st-radius-shift} at a complete reflection at wall $1$ or $2$ with $K=K_q^{(s)}$ from the left, $m=K-1$, $R=R_{ST}(l_i)\leq R_{\vb}(l_i)$ and $r=R_{ST}(r_i^-)<R$. All estimates are on the exit ball by restriction. Write $Z$ for the coefficient that changes, $S$ at wall $1$ and $T$ at wall $2$, and put $g=\log|2C_i|$. Writing $P_3$ for the row of coefficients of $E$ in the fixed frame, we obtain from~\eqref{eq:log-transfer-one}--\eqref{eq:log-transfer-two}
\bse
\bel{eq:st-transfer-input}
 Z^+=Z+\mathcal A_i-c_i\ehat g+\mathcal R_i,\qquad
 c_i=\frac{u_i}{C_i}P_3,\qquad
 \mathcal A_i=\frac1{C_i}
 \begin{cases}
 Eu_i+u_i(H+\vT_3),&A_i=1,\\
 Eu_i-u_iH-u_i^2 V/C_i,&A_i=2 .
 \end{cases}
\ee
Here $\mathcal R_i$ denotes the corresponding component error. We use $Eu_i$ through $m$ only with the extra velocity derivative available. In particular at the radius $R_{\vb}$ one needs the first shift through $K-2$ and the velocity tail at the next order. The frame and the coefficients in $\mathcal A_i$ are taken at entry.

Let $\nu_i=\inf|C_i|$. The positive orders of $1/C_i$ cost at most $\nu_i^{-1}(\exp(|g|_{r,m,+})-1)$ by expansion about each point value. The derivatives inside the exponential are those of the logarithm. At the top order differentiate the identity $C_i\ehat g=\ehat C_i$ another $m$ times. The terms with a derivative on $C_i$ are bounded by Step~{\bf 2} above, so
\bel{eq:st-transfer-top}
 \nu_i[\ehat g]_{m,r}\leq [\ehat C_i]_{m,r}
 +\|\ehat C_i\|_{G^\infty_{s,r|m-1}}\sum_{h=1}^m h[g]_{h,r}.
\ee
\ese
By~\eqref{eq:velocity-full-tail} at $z(l_i)$ the first term on the right is at most $C(r/z(l_i))^m e^{-\delta K}$ whenever the provisional estimates of~\autoref{cor:smaller-cutoff-energy} hold. Using $r>z(l_i)$ therefore requires a separate comparison. This calculation uses the energy at entry and leaves the cutoff unchanged until the exit.

For $\nu_i^+=\inf|Z^+|>0$ denote by $\omega_i=|Z^+|_{r,m,+}/\nu_i^+$ the relative size of the positive orders. In the next two formulas unmarked norms are at radius $r$ through order $m-1$. Define
\bse
\bel{eq:st-transfer-radius}
 \Delta R_i^{\rm abs}=\frac{K^{s-1}\|c_i\|_\infty}{\nu_i^+},
 \qquad
 \lambda_i^{\rm rel}(r)=\frac{1}{\nu_i^+}
 \Bigl(\|\ehat c_i\|+\frac{\|c_i\|_\infty}{\nu_i}\|\ehat C_i\|\Bigr).
\ee
Since $h(r/R)^h\leq r(1-(r/R)^h)/(R-r)$,~\eqref{eq:st-radius-shift} and~\eqref{eq:st-transfer-top} give
\bel{eq:st-transfer-budget}
\begin{aligned}
 \omega_i
 &\leq \frac{|Z|_{r,m,+}+|\mathcal A_i|_{r,m,+}+|\mathcal R_i|_{r,m,+}}{\nu_i^+}
    +\frac{\|c_i\|_\infty}{\nu_i\nu_i^+}[\ehat C_i]_{m,r}\\
 &\quad+\frac{\Delta R_i^{\rm abs}+r\lambda_i^{\rm rel}(r)}{R-r}
             \bigl(|g|_{R,m,+}-|g|_{r,m,+}\bigr),\qquad
 \bigl|\log|Z^+|\bigr|_{r,m,+}\leq\sum_{j=1}^m\frac{\omega_i^j}{j}.
\end{aligned}
\ee
\ese
The logarithm estimate follows by expanding about the value at each point, since powers above $m$ do not contribute through order $m$. For $\omega_i<1$ the sum is at most $\omega_i/(1-\omega_i)$. Differentiating $c_i$ gives
\bel{eq:st-differentiated-row}
 \|\ehat c_i\|\leq
 \frac{\exp(|g|_{r,m,+})}{\nu_i}
 \Bigl(\|P_3\|\bigl(\|\ehat u_i\|+\|u_i\|\,\|\ehat g\|\bigr)
             +\|u_i\|\,\|\ehat P_3\|\Bigr).
\ee
Thus the term with $\ehat u_i$ need not carry the small factor $U_i$. No lower bound on $Z$ is used. Without $\nu_i^+>0$ we use~\eqref{eq:st-transfer-input} for $Z^+$ itself and postpone taking its logarithm. At an exit we first recover the new orders of the original fields by~\eqref{eq:exit-tail}. Each change of domain or visit to wall $3$ requires a fresh check of the coefficient to be inverted.

\paragraph{Comparison with the remaining radius.}
To bound the coefficient of the difference of seminorms in~\eqref{eq:st-transfer-budget} by one it suffices to take $R\geq\Delta R_i^{\rm abs}+(1+\lambda_i^{\rm rel}(r))r$. For consecutive transfers numbered $i$ through $j$ at prescribed radii, put $\Pi_{i,k}=\prod_{h=i}^{k-1}(1+\lambda_h^{\rm rel}(R_h^+))$, where $R_h^+$ is the outgoing radius. For radii nonincreasing between transfers, substitution gives
\bel{eq:st-transfer-iteration}
 R_{ST}(l_i)\geq
 \sum_{k=i}^j\Pi_{i,k}\Delta R_k^{\rm abs}+\Pi_{i,j+1}R_j^+ .
\ee
The one-step inequalities must be checked at each restart. With the frame bound, $\Delta R_k^{\rm abs}\lesssim\widetilde t_k^{\delta_s}U_k/(\nu_k\nu_k^+)$. On any block where $(\nu_k\nu_k^+)^{-1}\lesssim e^{p\hstop(l_k)}$ for fixed $p\geq0$,~\autoref{lem:weighted-velocity-changes} bounds the sum without the factors $\Pi_{i,k}$. Write $\varepsilon_s=1/s-1/2$. Even with these factors the bound is $C\widetilde t_i^{-\varepsilon_s}\ell_i^{\beta/2+p}$ if $\Pi_{i,k}\lesssim(\widetilde t_k/\widetilde t_i)^\kappa$ with $\kappa<\varepsilon_s$. Indeed the dyadic proof then has ratio $2^{\kappa-\varepsilon_s}$ before the logarithmic factors. This only tests the radius spent on the derivative. The composition, the other sources and the errors in~\eqref{eq:st-transfer-budget} must still be estimated.

The distinction between absolute and relative losses matters even for one reflection. Take the amplitudes and the radius $z$ of~\autoref{prop:three-first-only}, so $\Xi_{\vS}(t)\lesssim(2+t)^\alpha$ and $z(l_i)\widetilde t_i^p=o(1)$ for $p>2\alpha+1$. Here $p$ is the exponent in~\eqref{eq:velocity-shifts}. At a completed reflection at wall $1$ or $2$ with $\nu_i^+>0$, the inverse frame bound gives $|P_3(x_*)|\gtrsim1$. By~\eqref{eq:passage-size-ridge} and $\rho^2\gtrsim 2+t$, $2+r_i\lesssim\widetilde t_i\ell_i^{3\beta}$. Using~\eqref{eq:three-log-speed}, the upper bounds for $|C_i(x_*)|$ and $|Z^+(x_*)|$, and just $K^{s-1}\geq1$, we obtain
\bel{eq:st-radius-comparison}
 \Delta R_i^{\rm abs}\gtrsim
 \frac{|u_i(x_*)|}{|C_i(x_*)|\,|Z^+(x_*)|}
 \gtrsim \widetilde t_i^{-2\alpha-1/2}\ell_i^{-3\beta(\alpha+1/2)},
 \qquad z(l_i)=o(\Delta R_i^{\rm abs}).
\ee
Consequently starting with $R_{\vb}(l_i)=z(l_i)$ leaves too little radius for this direct estimate, even if the absolute costs are summable. The lower bound concerns this comparison alone. It leaves open how much radius the evolution actually requires.

Finally, by the product rule and restriction, if $z(l_i)\leq R_{ST}(l_i)=R$ then
\bel{eq:st-return-numerator}
 \|\ehat C_i\|_{G^\infty_{s,z(l_i)|K-2}}
 \leq \|C_i\|_\infty e^{|g|_{R,m,+}}
     \frac1R\sum_{h=1}^m h^s\bigl(z(l_i)/R\bigr)^{h-1}[g]_{h,R}.
\ee
For $z(l_i)/R$ bounded strictly below one the sum costs at most a constant times $|g|_{R,m,+}$. For~\eqref{eq:three-entry-numerator} the entire right-hand side must be compared with $\hder(l_i)$. Alternatively one can test~\eqref{eq:three-pair-small} only in the indicated direction and use~\eqref{eq:three-profile-dyadic} for the full norm. Neither comparison follows from a bound at a smaller radius. The first variation still requires~\eqref{eq:three-weak-var}.
For the last derivative we compare $(K-1)\log^+(r/z(l_i))$ with $\delta K$ in~\eqref{eq:st-transfer-top}.
\phantomsection\label{rates:use:24174}

\paragraph{The derivative cost after using the energy.}
For logarithmic thickness, fix the last observed entrance $j$, put $\nu=1+\beta/2$ and let $J=\lceil C_*\ell_j^\nu\rceil$ cover~\eqref{eq:three-entry-central} for the solution or~\eqref{eq:three-check-order} for the variation. In the latter calculation the constants may depend on $L$. To compute the required derivatives at $x_*$ we may use the following numbers of spatial derivatives at earlier entrances
\bse
\bel{eq:three-backward-orders}
 m_i=J+2+j-i\lesssim\ell_j^\nu,\qquad i\leq j.
\ee
Indeed~\eqref{eq:upper-transfer} introduces at most one spatial derivative at each step, including after variation at fixed times. This count is for the transfer only. If $m_i$ exceeds the cutoff at an early entrance, we use the initial data and the errors at their times of insertion with the auxiliary weights of~\eqref{eq:auxiliary-weight-cost}. We do not assume a bootstrap estimate through $m_i$ there.

For $0<r<R$ the proof of~\autoref{lem:st-radius-shift} now gives, at $x_*$,
\bel{eq:three-backward-shift}
 \sum_{k=0}^{m_{i+1}}[\ehat g]_{k,r}
 \leq\frac{m_i^{s-1}}{R-r}
 \bigl(|g|_{R,m_i,+}-|g|_{r,m_i,+}\bigr).
\ee
\ese
The term $k=m_{i+1}$ uses $k+1=m_i$ and is included in the difference. This estimate applies to the factor on which the derivative acts. Derivatives of its multiplier still require Step~{\bf 2} of that lemma. The factor $m_i^{s-1}$ grows at most as a power of $\ell_j$.

In particular the velocity is available on a larger range of radii for these orders. For any fixed $\theta>0$ and $0<R\leq\widetilde t_i^{-\theta}$, on the part of the history with $\widetilde t_i\geq\sqrt{\widetilde t_j}$,
\bel{eq:three-backward-velocity}
 \sum_{k=0}^{m_i} [u_i]_{k,R}
 \lesssim \widetilde t_i^{-1/2}+R+R^2\sqrt{\widetilde t_i}/L .
\ee
Indeed Step~{\bf 1} of~\autoref{prop:three-initial-jets} bounds $\ehat^2u_i$ at a fixed smaller radius $R_*>0$ and order $s_*=s+B$ by $C\sqrt{\widetilde t_i}/L$. This follows by applying the whole reflection product to the initial derivatives and using~\eqref{eq:auxiliary-weight-cost} on the errors. The ratio of the weights through $m_i$ is bounded by $(Rm_i^B/R_*)^k\leq1$ since $\ell_j\leq2\ell_i$. The two lowest orders use the incoming speed and its first derivative. Consequently the velocity estimate allows $R=\widetilde t_i^{-1/2+o(1)}$ on this range.

\paragraph{The part of the radius spent on the undifferentiated multiplier.}
Return to the transfer of $Z$ itself in~\eqref{eq:st-transfer-input}. Only the incoming coefficient is inverted. Fix $h\leq j$ with $\widetilde t_h\geq\sqrt{\widetilde t_j}$ and put $W_i=e^{\hstop(l_i)}$. The following estimate includes the incoming speed at $j$, whether or not its exit has been observed. For fixed $p\geq0$,
\bel{eq:three-backward-budget}
 \sum_{i=h}^j m_i^{s-1}W_i^p U_i
 \lesssim_p
 \frac{\ell_h^{(s-1)\nu+\beta/2+p}}{\sqrt{\widetilde t_h}} .
\ee
Indeed $m_i\lesssim\ell_h^\nu$. Use~\eqref{eq:velocity-change-block} and Step~{\bf 2} of~\autoref{lem:weighted-velocity-changes} on successive dyadic intervals starting at $\widetilde t_h$, now with no power of time in the weight. The resulting series has ratio $2^{-1/2}$ before the logarithmic factors. For the alternative margin~\eqref{eq:elephant-stop}, the same calculation with the same velocity bounds replaces $\ell_h^p$ by $W_h^p$, since $W_i^p/W_h^p\leq(\widetilde t_i/\widetilde t_h)^{o(1)}$ uniformly for $i\geq h$.

In particular, measure each positive order of $Z$ with the multiplier $W_i$ at that step. Since $|c_i(x_*)|\lesssim W_i U_i$, the derivative on $g$ in~\eqref{eq:three-backward-shift} can be paid for by radii
\bel{eq:three-backward-radii}
 R_i=\widetilde t_i^{-1/2}+C\sum_{b=i}^j m_b^{s-1}W_b^2 U_b,\qquad h\leq i\leq j .
\ee
Indeed $R_i-R_{i+1}\geq C m_i^{s-1}W_i^2U_i$ for $i<j$. Thus the coefficient of the difference of the two seminorms is at most one for $C$ large enough, and~\eqref{eq:three-backward-budget} places every $R_i$ in the range of~\eqref{eq:three-backward-velocity}. The sum is chosen for a fixed observed history and is never differentiated. The term $b=j$ reserves a radius at entry without applying a reflection there. The following calculation includes derivatives on $c_i$, the change of weights and the positive orders of $\mathcal A_i$. In particular it uses no lower bound for $Z^+$ at a wall where $Z^+$ is inactive.
\phantomsection\label{rates:use:24214}

\subsection{The two logarithms on an alternation}
We keep $S,T$ themselves at order zero. At positive orders we use $\tau=\log|T|$ at wall $1$ and $\sigma=\log|S|$ at wall $2$. The useful product pairs the coefficient at one entrance with the coefficient at the next entrance. Thus neither logarithm is taken at a time when its coefficient may vanish.

Number the entrances locally from $1$ through $m\geq2$. They alternate between walls $1$ and $2$. All derivatives are taken at fixed times before restriction to the common ball or evaluation at $x_*$. Let $C_i=C_{A_i}(l_i)$ for $i\geq1$ and let $C_0$ be the other coefficient at $l_1$. Put
\bse
\bel{eq:st-log-entrances}
 G_i=\log|C_i|\quad(i\geq1),\qquad
 \widetilde H_i=C_{i-1} C_i,\qquad
 E_i=\ve_3(l_i)=P_{3,i}\ehat .
\ee
Thus $G_i$ equals $\tau(l_i)-\log 2$ or $\sigma(l_i)-\log 2$. For $1\leq i<m$ write~\eqref{eq:st-transfer-input} in the form
\bel{eq:st-log-traces}
 2(\widetilde H_{i+1}-\widetilde H_i)
 =E_i u_i-u_i E_iG_i+\mathcal B_i,\qquad
 \mathcal B_i=C_i\mathcal A_i-E_i u_i+\epsilon_i .
\ee
\ese
Here $\epsilon_i$ is $C_i$ times the sum of the error in~\eqref{eq:st-transfer-input}, the free change of the opposite component from exit to $l_{i+1}$ and $2(C_{3-A_i}(l_i)-C_{i-1})$. The last difference vanishes for $i=1$ and otherwise measures the change of the preceding active coefficient. In the dominant transfer $\widetilde H_i=(ST)(l_i)/4$. For the actual solution the two factors are taken at their respective entrances.

At $1\leq b\leq m$ the two logarithms satisfy
\bse
\bel{eq:st-log-individual}
 G_b=(-1)^{b-1}G_1+\sum_{h=2}^b(-1)^{b-h}\log|\widetilde H_h| .
\ee
Substitute this identity into~\eqref{eq:st-log-traces} and sum up to $b-1$. With
\bel{eq:st-log-forcing}
 \mathcal U_{bh}=\sum_{i=h}^{b-1}(-1)^{i-h}u_iP_{3,i},\qquad
 \mathcal F_b=\widetilde H_1+\tfrac12\sum_{i<b}E_i u_i
                 -\tfrac12\mathcal U_{b1}\ehat G_1 ,
\ee
we obtain the exact formula
\bel{eq:st-log-paired}
 \widetilde H_b=\mathcal F_b+\tfrac12\sum_{i<b}\mathcal B_i
      -\tfrac12\sum_{h=2}^{b-1}\mathcal U_{bh}\ehat\log|\widetilde H_h| .
\ee
\ese
There is no division by a speed or by $C_0$. The rows $P_{3,i}$ include the changes of frame. For an observation in the last bounce this calculation stops at its entrance. One then uses the partial integral in~\eqref{eq:upper-transfer}. We include intervening passages at wall $3$ in~\autoref{prop:st-log-wall} below.

For $x\geq0$ put
\be
 \Phi_s(x)=\sum_{k\geq0}\frac{x^k}{(k!)^{s-1}},\qquad
 \Psi_s(x)=\sum_{k\geq1}\frac{x^k}{k(k!)^{s-1}} .
\ee
The first series bounds the inverse expansion and the second the logarithmic expansion.

\begin{lemma}[Propagation of the two logarithms through an alternation]\label{lem:st-log-pair-radius}
For $R^{(2)}\geq\cdots\geq R^{(m)}>0$ and $M>0$ let $U_h^0$ and $U_h^+(r)$ be the order zero and positive sums of $(\mathcal U_{bh})_{h<b\leq m}$, the latter through $p_{h+1}$ at $r$. Assume
\bse
\bel{eq:st-log-source}
 |(\mathcal F_b)_{2\leq b\leq m}|_{R^{(2)},p_2,+}
 +\tfrac12|\mathcal B_1|_{R^{(2)},p_2,+}
 +\tfrac12\sum_{h=2}^{m-1}|\mathcal B_h|_{R^{(h+1)},p_{h+1},+}\leq M ,
\ee
and, for $2\leq h<m$, with $R=R^{(h)}$, $r=R^{(h+1)}$ and $x=rM/(R\nu_h)$,
\bel{eq:st-log-spend}
 2\nu_h(R-r)\geq
 p_h^{s-1} U_h^0
 + U_h^0\bigl(\Phi_s(x)-1\bigr)+ U_h^+(r)\Phi_s(x) .
\ee
Then $|\widetilde H_h|_{R^{(h)},p_h,+}\leq M$ for $2\leq h\leq m$, and for $0<r\leq R^{(b)}$
\bel{eq:st-log-propagate}
 |G_b|_{r,p_b,+}\leq |G_1|_{r,p_b,+}
          +\sum_{h=2}^b\Psi_s\bigl(rM/(R^{(h)}\nu_h)\bigr),\qquad 2\leq b\leq m .
\ee
\ese
\end{lemma}
We determine the radii backwards from the last entrance. Only the undifferentiated multiplier carries $p_h^{s-1}$. At the first entrance the bound on~\eqref{eq:st-log-forcing} includes a derivative of $G_1$.
\phantomsection\label{rates:use:24276}

\begin{proof}
\noindent{\bf 1.} \emph{Only one derivative per transfer.}
In~\eqref{eq:st-log-paired} keep all $\mathcal F_b$ and insert the other terms in increasing order of their indices. Initially include $\mathcal B_1/2$ for all $b\geq2$. Before step $h$ the entry of index $h$ is already $\widetilde H_h$. Let $N_h(R)$ be the positive sum of this list at radius $R$ through $p_h$. At step $h$ only entries with $b>h$ change. First take $r<R$. By~\eqref{eq:three-backward-shift},
\bse
\be
 \|\ehat\widetilde H_h\|_{r,p_h-1}
 \leq\frac{p_h^{s-1}}{R-r}\bigl(N_h(R)-N_h(r)\bigr).
\ee
Indeed each difference of weights is nonnegative and multiplies the maximum over the same list. With $N_h(R)\leq M$, expansion at the point value gives
\be
 |1/\widetilde H_h|_{r,p_h-1,+}
 \leq \nu_h^{-1}\bigl(\Phi_s(x)-1\bigr).
\ee
\ese
In a product of $a$ positive orders the multinomial coefficient is at least $a!$, giving the gain $(a!)^{1-s}$. The logarithm has the additional factor $1/a$. In particular no smallness of $M/\nu_h$ is required.

\vskip.2cm
\noindent{\bf 2.} \emph{Derivatives on the multiplier.}
Write $c=(\mathcal U_{bh}/\widetilde H_h)_{b>h}$. Then
\bse
\be
 \nu_h |c|_{r,p_h-1,+}
 \leq U_h^0\bigl(\Phi_s(x)-1\bigr)+U_h^+(r)\Phi_s(x).
\ee
If $l\geq1$ derivatives fall on $c$ and the remaining factor has order $j\geq1$ including the displayed derivative, the product of the two order sums has multiplier
\be
 \frac{j^s}{r}\binom{j+l-1}{l}^{1-s}
 \leq\frac jr,\qquad j r^{j-1}\leq\frac{R^j-r^j}{R-r}.
\ee
\ese
The same inequalities apply when one derivative is the variation, since fixing its position only reduces the number of terms in the product rule. Thus the terms with $l\geq1$ cost at most $|c|_{r,p_h-1,+}(N_h(R)-N_h(r))/(R-r)$. Only $l=0$ costs the extra factor $p_h^{s-1}$ of Step~{\bf 1}.

\vskip.2cm
\noindent{\bf 3.} \emph{Summation to the last entrance.}
By~\eqref{eq:st-log-spend}, half the norm of $c\ehat\widetilde H_h$ over $b>h$ costs at most $N_h(R)-N_h(r)$. If $R=r$ the row is zero through the required order. Hence
\be
 N_{h+1}(r)\leq N_h(R)+\tfrac12|\mathcal B_h|_{r,p_h-1,+}.
\ee
Induction using~\eqref{eq:st-log-source} gives $N_h(R^{(h)})\leq M$. Restriction from $R^{(h)}$ to $r\leq R^{(b)}$ gains at least $r/R^{(h)}$ on positive orders for $h\leq b$. The logarithmic expansion in~\eqref{eq:st-log-individual} proves~\eqref{eq:st-log-propagate}.
\end{proof}

\paragraph{The incoming speeds in the decrease of radius.}
In the dominant transfer the row $P_{3,i}$ is constant and $u_i$ is an arithmetic progression. For $h<m$ let $q$ be the last index of the parity of $h$ in $h,\ldots,b-1$. The sum of signed speeds is $u_h+(q-h)(u_m-u_h)/(2(m-h))$ when $b-h$ is odd, and $-(b-h)(u_m-u_h)/(2(m-h))$ otherwise. Thus
\bel{eq:st-log-ratio-total}
 \|(\mathcal U_{bh})_{b>h}\|_{r,p}
 \leq \|P_{3,1}\|_{r,p}\bigl(\|u_h\|_{r,p}+\|u_m\|_{r,p}\bigr).
\ee
At order zero the speed factor is at most $|u_h|$, since the negative speeds increase towards zero. We next justify the same calculation with the actual traces. Put $D=\widetilde t_m$, $\ell={\log D}$ and take $J$ from the observation at $m$. Let
\bse
\bel{eq:st-log-affine}
 u_i^\circ=u_1+(i-1)(\vb^1+\vb^2)(l_1),\qquad P_{3,i}^\circ=P_{3,1}.
\ee
Use these fields in~\eqref{eq:st-log-forcing}, with the actual $G_1,\widetilde H_1$, to define $\mathcal U^\circ,\mathcal F^\circ$. Thus the sum of the $E_i u_i$ in $\mathcal F_b^\circ$ is $(b-1)E_1(u_1+u_{b-1}^\circ)/2$. For $H=\vT^1{}_{13}-\vT^2{}_{23}$, $V=\vT^2{}_{13}$ and $g_i=u_i/C_i$, denote the error in the algebraic change by
\bel{eq:st-log-ev}
 \mathcal E_i=(H,V,\vT_3)(l_{i+1})-(H,V,\vT_3)(l_i)
       -(2\mathbf1_{\{A_i=2\}}V(l_i)g_i,0,0).
\ee
\ese

\begin{lemma}[Errors in the logarithmic transfer at the orders needed at entry]\label{lem:st-log-actual}
On the bootstrap interval of~\autoref{subsec:three-quadratic} with logarithmic thickness, take any fixed $A>0$. For $R\leq D^A$ and first variation multiplier $\vartheta$ with $\vartheta\varepsilon\leq D^A$, at $x_*$ one has
\bel{eq:st-log-actual}
\begin{aligned}
 &\sum_{i<m}\bigl(\|\mathcal E_i\|_{R,p_2}+\|\epsilon_i\|_{R,p_2}\bigr)
   +\sum_{b=2}^m\|\mathcal F_b-\mathcal F_b^\circ\|_{R,p_2}\\
 &\qquad+\sum_{1\leq h<b\leq m}\|\mathcal U_{bh}-\mathcal U^\circ_{bh}\|_{R,p_2}
 \ \lesssim_{A,L}\exp\bigl(-c\hsub(l_1)\bigr).
\end{aligned}
\ee
The reference estimate is uniform in $L$. For the unit pointwise normalization of~\autoref{prop:three-uniform-variation} one can take $\vartheta\leq D^A$ with a uniform constant. The last passage may be incomplete.
\end{lemma}
\phantomsection\label{rates:use:24349}

\begin{proof}
\noindent{\bf 1.} \emph{Orders of differentiation on the whole interval.}
Step~{\bf 2} of~\autoref{lem:three-speed-sums} gives $D/\widetilde t_1\lesssim\ell^C$. Indeed the sum $\vb^1+\vb^2$ is preserved up to rapidly decreasing errors, is at least $c\widetilde t_1^{-1/2}\ell^{-7\beta/2}$ at entry and is at most $CD^{-1/2}\ell^{\beta/2}$ at the last entrance. Consequently $p_2+4\lesssim\ell^{1+\beta/2}$ is below the old cutoff throughout the alternation. First work at a common radius $D^{-P}$ below $z$ and the variation radius $z_1$, taking $P$ sufficiently large. The reference sums are polynomial in $D$, and the positive orders of each reference field can be made smaller than any prescribed inverse power by increasing $P$. Indeed the positive sum at $D^{-P}$ is at most $D^{-P}/z$ times that at $z$ in the same convention. The change from square sums to sums of absolute values costs at most $3^{k/2}$ at order $k$, absorbed in the same decrease. Thus we can divide at the center by the incoming $C_i$ and at completed reflections by $u_{\rm out}-u_i$ using~\eqref{eq:three-log-speed} and the outgoing sign. The geometric series at the point values cost only powers of $D$.

\vskip.2cm
\noindent{\bf 2.} \emph{The errors before taking logarithms.}
In~\eqref{eq:upper-primitive}--\eqref{eq:upper-transfer} each discarded force has a factor $\exp(-c\hsub(l_1))$ by the inactive wall estimate~\eqref{eq:inactive-first-shift}. On the free flights the same bound holds for every wall. At this radius each fixed shift of the truncated sum costs at most a fixed power of $D$, by the factorial ratio. Integration costs at most $D$. The active coefficient and $P_{3,i}$ have only discarded changes during each bounce at walls $1,2$ by~\eqref{Edom}, \eqref{Sdom} and~\eqref{Tdom}. At each completed exit use the normal energy identity for $u_{\rm out}^2-u_i^2$ before division. This gives the same exponential factor for the reflection error. Substituting $I_i=-g_i$ up to this error into~\eqref{eq:upper-transfer} yields~\eqref{eq:three-physical-step} with that accuracy. It also bounds the drift of the preceding active coefficient in~\eqref{eq:st-log-traces}. For the first variation only one factor is varied. By~\eqref{eq:position-coarse-variation} and the argument following~\eqref{eq:three-frozen-variation-tail} the additional cost, including the multiplier, is at most $C_LD^A\exp(C_LD^{2\delta}\ell)$. For the unit normalization use Step~{\bf 1} of~\autoref{prop:three-uniform-variation} at $z_1$ before taking out fixed derivatives.

\vskip.2cm
\noindent{\bf 3.} \emph{The two sums of incoming velocities.}
Sum the errors in $\vb^1+\vb^2$ and then in $u_{i+1}-u_i$ using the two reflection formulas. This costs at most $Cm^2$ and gives~\eqref{eq:st-log-affine} up to the preceding errors. The frame row needs only one summation. In~\eqref{eq:st-log-forcing} the derivative of $G_1$ is computed at $D^{-P}$ as $\ehat C_1/C_1$. Thus every difference contains at least one error, with at most one first variation in each product. Passing to $R$ through $p_2$ costs at most $\exp((A+P)p_2\log D)$. Both this cost and the polynomial factors are absorbed by the smallest switching level. Only the $m-1$ completed passages have been used.
\end{proof}

In particular the bound~\eqref{eq:st-log-ratio-total} holds for the actual rows with $u_h^\circ,u_m^\circ$ on the right, up to~\eqref{eq:st-log-actual}. At order zero one obtains by~\eqref{eq:three-backward-budget} with the two successive active margins
\be
 \sum_{h=k}^{m-1}\frac{p_h^{s-1}}{\nu_h}
       \max_{b>h}|\mathcal U_{bh}(x_*)|
 \lesssim \frac{\ell_k^{(s-1)(1+\beta/2)+\beta/2+2}}{\sqrt{\widetilde t_k}},
 \qquad 2\leq k<m .
\ee
\begin{corollary}[Algebraic terms in the equations for the two logarithms]\label{cor:st-log-algebraic}
Under the assumptions of~\autoref{lem:st-log-actual}, take $R^{(2)}\leq D^A$ and put $x_h=R^{(h+1)}M/(R^{(h)}\nu_h)$ for $2\leq h<m$. In~\autoref{lem:st-log-pair-radius} suppose that $M^{-1}\lesssim\ell^C$, the first term of~\eqref{eq:st-log-source} computed with $\mathcal F^\circ$ is at most $M/2$, and
\bse
\bel{eq:st-log-incoming}
 \begin{aligned}
 \|(H,V,\vT_3)(l_1)\|_{R^{(2)},p_2}+\sqrt D\max_{1\leq i\leq m}
       \|u_i^\circ\|_{R^{(2)},p_2}&\lesssim\ell^C,\\
 \mathcal L\coloneqq |G_1|_{R^{(2)},p_2,+}+\sum_{h=2}^{m-1}\Psi_s(x_h)&=o(\ell^s).
 \end{aligned}
\ee
Under~\eqref{eq:st-log-spend} the error in replacing $\mathcal F$ by $\mathcal F^\circ$ and the remaining terms in~\eqref{eq:st-log-source} have sum at most $D^{-1/2+o(1)}$. In particular the conclusions of~\autoref{lem:st-log-pair-radius} hold for large $D$. The second line of~\eqref{eq:st-log-incoming} holds for bounded $x_h$ and bounded $|G_1|_{R^{(2)},p_2,+}$ whenever
\bel{eq:st-log-window}
 2<\beta<2s .
\ee
\ese
\end{corollary}
Only $x_h$ at the next radius enters, and $x_m$ does not occur. The rolling margins alone give no uniform upper bound for $M/\nu_h$.
\phantomsection\label{rates:use:24388}

\begin{proof}
\noindent{\bf 1.} \emph{Exponentiation of the positive orders.}
For a nonvanishing coefficient $C$ and $G=\log|C|$, the product estimate of Step~{\bf 1} of~\autoref{lem:st-log-pair-radius} and the exponential series give
\be
 \|1/C\|_{r,p}\leq\frac1{|C(x_*)|}
 \sum_{a=0}^p\frac{|G|_{r,p,+}^a}{(a!)^s}
 \leq\frac{\exp\bigl(s|G|_{r,p,+}^{1/s}\bigr)}{|C(x_*)|}.
\ee
The last inequality follows by taking the $s$-th power of the exponential series with argument $|G|_{r,p,+}^{1/s}$. It also holds with the weighted first variation, by the same ordered product rule.

\vskip.2cm
\noindent{\bf 2.} \emph{The algebraic changes.}
Set $R^{(1)}=R^{(2)}$ and $p_1=p_2$ locally. By the velocity comparison in Step~{\bf 3} of~\autoref{lem:st-log-actual} the first line of~\eqref{eq:st-log-incoming} holds also for the actual $u_i$. Start with $G_1$ and proceed in the order of the proof of~\autoref{lem:st-log-pair-radius}. Before inserting $\mathcal B_i$, the product $\widetilde H_i$ is available for $i\geq2$. As long as the preceding partial sums in~\eqref{eq:st-log-source} are at most $M$, formula~\eqref{eq:st-log-propagate} gives $|G_i|_{R^{(i+1)},p_{i+1},+}\leq\mathcal L$ for $2\leq i<m$, since $R^{(i+1)}\leq R^{(h+1)}$ for $h\leq i$. The active margin gives $|C_i(x_*)|^{-1}\lesssim\ell$. Consequently $g_i=u_i/C_i$ has norm $D^{-1/2+o(1)}$ at the radius and order of insertion, also for $i=1$. By~\eqref{eq:three-physical-step} only $H$ changes in the dominant transfer, by $2Vg_i$ at wall $2$. In the actual transfer~\eqref{eq:st-log-actual} first bounds $V,\vT_3$ and then $H$ by fixed powers of $\ell$ at the successive radii. Thus the norm of $\mathcal B_i-\epsilon_i$ is $D^{-1/2+o(1)}$ by~\eqref{eq:st-transfer-input}. There are at most a fixed power of $\ell$ such terms, so their sum, including the separate errors in positive orders, is $o(M)$. This proves the induction. Finally the duration comparison in~\autoref{lem:st-log-actual} and the count in~\autoref{cor:logarithmic-bounce-count} give $m\lesssim(1+\log\ell)\ell^{\beta/2}=o(\ell^s)$ in~\eqref{eq:st-log-window}.
\end{proof}

\paragraph{The radius required at the first entrance.}
For the last coefficient we need its derivative, so we stop the logarithmic estimate one entrance earlier. For a given incoming radius $R_{\rm in}\leq D^A$ set
\bse
\bel{eq:st-log-first}
 M=\max\Bigl(2|(\mathcal F_b^\circ)_{2\leq b\leq m}|_{R_{\rm in},p_2,+},
               \min_{1\leq h<m}|C_h(x_*)|^2\Bigr).
\ee
The active margins give $M^{-1}\lesssim\ell^2$. The identity $C_m=\widetilde H_m/C_{m-1}$ suggests taking
\bel{eq:st-log-end}
 r_*=\max\Bigl(2z(l_m),\frac{|C_m(x_*)|+M/|C_{m-1}(x_*)|}{\hder(l_m)}\Bigr),
 \qquad R^{(m)}=(1+\ell^s)r_* .
\ee
\ese
For the variation include twice its testing radius from~\eqref{eq:three-weak-var} in the maximum. Work backwards, taking equality in~\eqref{eq:st-log-spend} at each step. For fixed $r$ the left side increases strictly from zero to infinity and the right side is nonincreasing in $R\geq r$. For fixed $R$ the right side is nondecreasing in $r$. Hence there is a unique choice at each step and the resulting $R^{(2)}$ is the smallest radius allowed by these inequalities for this $M$ and this final radius. For $m=2$ there is no intermediate step.

Suppose $R^{(2)}\leq R_{\rm in}$ and~\eqref{eq:st-log-incoming} holds at the resulting radii. By~\autoref{cor:st-log-algebraic} and~\eqref{eq:st-log-propagate}, $|G_{m-1}|_{R^{(m)},p_m,+}\leq\mathcal L$, also for $m=2$ by definition. Thus $|G_{m-1}|_{r_*,p_m,+}\leq\mathcal L/(1+\ell^s)=o(1)$. By~\eqref{eq:st-log-source} and~\autoref{lem:st-log-pair-radius}, the positive orders of $\widetilde H_m$ cost at most $M$. Exponentiating $-G_{m-1}$ and using the product rule gives
\bse
\be
 \|C_m\|_{r_*,p_m}
 \lesssim_s\frac{|\widetilde H_m(x_*)|+M}{|C_{m-1}(x_*)|}
 =|C_m(x_*)|+\frac{M}{|C_{m-1}(x_*)|}.
\ee
Through the orders of~\eqref{eq:three-entry-central}, the factorial ratio therefore gives
\bel{eq:st-log-end-cost}
 \|\ehat C_m\|_{z(l_m),J}\lesssim_s
 \frac{|C_m(x_*)|+M/|C_{m-1}(x_*)|}{r_*}\leq\hder(l_m).
\ee
\ese
Indeed $\sup_{k\geq0}(k+1)^s2^{-k}<+\infty$. Under the two comparisons this proves~\eqref{eq:three-entry-numerator} on the ball. Replacing the displayed derivative by the variation costs the additional factor $1/\vartheta$. Thus~\eqref{eq:three-check-order} gives~\eqref{eq:three-weak-var} if $1/\vartheta$ is bounded by $C_L\varepsilon$ times a fixed power of $D$.

It remains to obtain the incoming bounds~\eqref{eq:st-log-incoming} at an incoming radius large enough for $R^{(2)}\leq R_{\rm in}$ and to propagate these estimates on successive intervals. The calculation does not require the exit of the current bounce.
The estimate involves no division by the last product. Summability of the term with $U_h^0$ alone does not give the required radius.
\phantomsection\label{rates:use:24437}

\paragraph{The same calculation across wall $3$.}
We can include passages at wall $3$ in the logarithmic estimate without taking a logarithm of an inactive coefficient. Consider a portion of the history with $D/\ell^B\leq 2+t\leq D$, $B>0$ fixed locally and $\ell={\log D}$. Let $D$ be the time scale of the last observed entrance. Number the entrances at walls $1,2$ from $1$ to $m\geq2$, including the last one if it is at either wall. We include all intervening passages at wall $3$ in the evolution. Direct passages contribute only the discarded terms. Put $\sigma_i=1$ at wall $1$ and $-1$ at wall $2$, and write $\mathcal J=\{h\geq2:\sigma_h\ne\sigma_{h-1}\}$. Use $H_h=(ST)(l_h)/4$ as in~\eqref{eq:three-switch-sum} below, and $\nu_h=|H_h(x_*)|$ only at changes. In~\eqref{eq:st-log-forcing} replace the two expressions by
\bse
\bel{eq:st-log-signed-rows}
 \mathcal U_{bh}=\sigma_h\bigl(\vb^1(l_h)-\vb^1(l_b)\bigr)P_{3,1},
\ee
\bel{eq:st-log-signed-input}
 \mathcal F_b=H_1+\tfrac12 E_1\bigl((2\vbtot+\vb^1)(l_b)-(2\vbtot+\vb^1)(l_1)\bigr)
             -\tfrac12\mathcal U_{b1}\ehat G_1 .
\ee
\ese
These formulas use velocities at fixed times. The error in freezing $\ve_3$ at $l_1$ will be included in the proof.

\begin{proposition}[The two logarithms across intervening passages at wall $3$]\label{prop:st-log-wall}
Under the bootstrap bounds of~\autoref{subsec:three-quadratic} for logarithmic thickness, take $J$ at the last observed entrance as in~\eqref{eq:three-backward-orders}, $p_h=J+2+2(m-h)$, $R^{(1)}=R^{(2)}$ and nonincreasing radii with
\bse
\bel{eq:st-log-wall-data}
 R^{(h)}=D^{-1/2+o(1)}\quad (1\leq h\leq m),\qquad
 \|(F,1/C_{A=3})(l_1)\|_{R^{(1)},p_1}\leq D^{o(1)}.
\ee
The bounds are uniform on the observed portion. Here $F$ is the list in~\eqref{eq:upper-transfer} and $C_{A=3}=\vS_2{}^3/2$. Take $M$ from~\eqref{eq:st-log-first} with~\eqref{eq:st-log-signed-input} at $R^{(1)}$. Require~\eqref{eq:st-log-spend} only at $h\in\mathcal J$, $h<m$, and suppose
\bel{eq:st-log-wall-size}
 |G_1|_{R^{(1)},p_1,+}+
 \sum_{\substack{h\in\mathcal J\\h<m}}\Psi_s\bigl(R^{(h+1)}M/(R^{(h)}\nu_h)\bigr)
 =o(\ell^s).
\ee
Then with the frozen cutoff~\eqref{eq:smaller-frozen-order} at $l_m$,
\bel{eq:st-log-wall-conclusion}
 \|\ehat C_m\|_{G^\infty_{s,z(l_m)|K_m-2}(\Mcal_{l_m})}
 \leq D^{1/2+o(1)} .
\ee
\ese
If the last observed entrance is at wall $3$ after $l_m$, the same estimate holds for its active coefficient there. The test including the first variation gives~\eqref{eq:three-weak-var} for $D R^{(1)}\vartheta\varepsilon\leq1$ and $(\vartheta\varepsilon)^{-1}$ bounded by a fixed power of $D$.
\end{proposition}
Only changes between walls $1$ and $2$ enter~\eqref{eq:st-log-wall-size}. It remains to verify the sufficient conditions on successive intervals.
\phantomsection\label{rates:use:24474}

\begin{proof}
\noindent{\bf 1.} \emph{The two velocity sums.}
At $R^{(1)}$ the full sums of all incoming normal velocities, including those at wall $3$, cost $D^{-1/2+o(1)}$ through $p_1$. For the reference solution this is~\eqref{eq:three-backward-velocity}, since $p_1\lesssim\ell^{1+\beta/2}$. For the variation apply~\eqref{eq:rolling-whole-transport} to the initial variation and the summable varied errors estimated after~\eqref{eq:three-frozen-variation-tail}. At radius one and Gevrey order $s_*$ this costs $C_L\varepsilon\sqrt D$ at the incoming normal. Indeed the matrix acts on every ordered derivative at fixed times and its norm to the final normal is bounded as in Step~{\bf 2} of~\autoref{prop:three-uniform-variation}. The change of weights costs at most $(\sqrt3 R^{(1)}p_1^{s_*-s})^k\leq1$ at spatial order $k$, and the variation brings the additional factor $\vartheta R^{(1)}/(k+1)^s$. This proves the claimed bound.

The discarded terms remain exponentially small by the proof of~\autoref{lem:st-log-actual}, now using the given time range in Step~{\bf 1}. The proof of Step~{\bf 2} of that lemma applies also at wall $3$ by~\eqref{eq:upper-transfer}. At walls $1,2$ the changes of $2\vbtot+\vb^1$ and $\vb^1$ are $u_i$ and $-\sigma_i u_i$, respectively, up to these errors. Both changes vanish to this accuracy at wall $3$. Thus~\eqref{eq:st-log-signed-rows} represents $\sum_{h\leq i<b}\sigma_i\sigma_h u_iP_{3,1}$ and the velocity difference in~\eqref{eq:st-log-signed-input} represents $\sum_{i<b}u_i$. In particular $M\leq D^{o(1)}$, since $\ehat G_1$ costs at most $D^{1/2+o(1)}$ after one shift. The lower bound $\nu_h\gtrsim\ell^{-2}$ at a change uses only the two active margins and the small change of the preceding coefficient at order zero, as in Step~{\bf 1} of~\autoref{prop:three-switch-test} below.

\vskip.2cm
\noindent{\bf 2.} \emph{The coefficient carried through wall $3$.}
Set $\eta_i=\log|C_{A_i}(l_{i+1})/C_i|$ for $i<m$. The exact identity~\eqref{eq:three-switch-identity} gives
\bel{eq:st-log-wall-change}
 G_b=\sigma_b\sigma_1G_1+
 \sum_{\substack{h\in\mathcal J\\ h\leq b}}\sigma_b\sigma_h\log|H_h|
 +\sum_{i<b}\sigma_b\sigma_i\eta_i .
\ee
We proceed in the order of~\autoref{lem:st-log-pair-radius}. At step $i<m$ suppose the positive sums for $H_h$, $2\leq h\leq i$, are at most $M$ at $R^{(h)},p_h$ and the earlier $\eta_h$ cost at most $D^{-1/2+o(1)}$ at $R^{(h+1)},p_{h+1}$. Then~\eqref{eq:st-log-wall-change} and~\eqref{eq:st-log-wall-size} give $|G_i|_{R^{(i+1)},p_i,+}=o(\ell^s)$. By~\eqref{eq:upper-primitive}, the reflection law and exponentiation of $-G_i$ as in~\autoref{cor:st-log-algebraic}, the integral over the completed passage costs at most $D^{-1/2+o(1)}$ at this radius through $p_i$. Its derivative costs at most $D^{o(1)}$ through $p_i-1$.

In~\eqref{eq:upper-transfer} the frame and inverse frame change only algebraically, by $D^{-1/2+o(1)}$. The spatial terms are additive and involve only the frame and one derivative of the integral. The algebraic changes of the shear and torsion cost at most $D^{-1/2+o(1)}$ times their norm. In particular the coefficient of wall $3$ has only this latter change. Its inverse costs $D^{o(1)}$ by the geometric series at $l_1$. At most one passage at wall $3$ intervenes, by the outgoing sign. Its integral costs $D^{-1/2+o(1)}$ through $p_i-1$ and its derivative costs $D^{o(1)}$ through $p_i-2=p_{i+1}$. These bounds are uniform by summation over at most a fixed power of $\ell$ transfers. More explicitly, one may first allow twice the initial inverse norm and twice the initial frame norms, enlarged by one. Summing the additive terms and using $\prod_i(1+D^{-1/2+o(1)})=1+o(1)$ bounds $F$ by $D^{o(1)}$ and improves both allowances. At wall $3$ the change of $S$ is $-I\vS_1{}^3$ and $T$ is unchanged up to the local errors. Therefore the relative change of the carried coefficient costs $D^{-1/2+o(1)}$, which proves the inductive estimate of $\eta_i$ by the logarithmic series.

\vskip.2cm
\noindent{\bf 3.} \emph{The product and the last entrance.}
In $2(H_{i+1}-H_i)$ the change at wall $3$ and the algebraic terms at the other walls cost $D^{-1/2+o(1)}$. Replacing $E_i$ by $E_1$ in $E_i u_i-u_i E_iG_i$ has the same cost by Step~{\bf 2}. The differentiated sum of the earlier $\eta_h$ in~\eqref{eq:st-log-wall-change} costs at most $D^{o(1)}$ and is multiplied by $u_i$. After summation this gives~\eqref{eq:st-log-paired} with $H_b$ in place of $\widetilde H_b$, the two expressions~\eqref{eq:st-log-signed-rows}--\eqref{eq:st-log-signed-input} and the derivative sum restricted to $h\in\mathcal J$. In the two velocity sums use the differences of velocities across each step before summing, so each local error is inserted at step $i$ through $p_{i+1}$ at $R^{(i+1)}$. Their total is $o(M)$ by~\eqref{eq:st-log-first} and the active margins. Thus the induction of~\autoref{lem:st-log-pair-radius} closes, with no derivative term at repeated labels. At $m$ the bound for $F(l_m)$ and a single shift give~\eqref{eq:st-log-wall-conclusion} by~\eqref{eq:three-entry-central}. A variation costs the same shift divided by $\vartheta$, so~\eqref{eq:three-check-order} gives the second conclusion. If the observation ends in this bounce no exit has been used.

\vskip.2cm
\noindent{\bf 4.} \emph{An observation at wall $3$.}
If wall $3$ is reached after $l_m$, use the completed transfer at $m$. For this estimate decrease $R^{(m)}$ by the factor
\be
 \bigl(1+2|C_m|_{R^{(m)},p_m,+}/|C_m(x_*)|\bigr)^{-1}=D^{-o(1)} .
\ee
The positive sum is then at most half the point value in modulus. The inverse series and Step~{\bf 2} bound the fields at the entrance to wall $3$ by $D^{o(1)}$ through $p_m-1=J+1$. This suffices for the same shift and variation estimates. For the interior of the unfinished passage one uses~\eqref{eq:upper-transfer} with the observed integral.
\end{proof}

\paragraph{The first derivatives in the radius comparison.}
By keeping just the first spatial derivatives in $U_h^+(r)$ and using $b=h+1$ in~\eqref{eq:st-log-signed-rows}, one obtains the following necessary condition for~\eqref{eq:st-log-spend} in this argument
\bel{eq:st-log-necessary}
 \sum_{\substack{h\in\mathcal J\\h<m}}
 \log\Bigl(1+\frac{\big|\ehat\big((\vb^1(l_h)-\vb^1(l_{h+1}))P_{3,1}\big)(x_*)\big|}{2\nu_h}\Bigr)
 \leq\log\frac{R^{(2)}}{R^{(m)}}=o(\ell).
\ee
Here the bars sum the absolute values of the components. Each summand is bounded by the logarithm of the corresponding ratio of radii. If the radii differ by at most a fixed power of $\ell$, the right side is $\Obig(\log\ell)$. This restriction concerns the estimate by absolute values. The summability estimate for the undifferentiated velocities does not control this sum. In particular, if its left side is not $o(\ell)$, one must improve the estimate of the differentiated row before applying this argument.

\paragraph{Reduction to the transverse velocity at a first failure.}
On the bootstrap interval of~\autoref{subsec:three-quadratic}, truncate the history at the first possible failure of the numerator estimate~\eqref{eq:three-entry-numerator}, or at the observation time if earlier. More precisely, use the fixed threshold $\hder(l_i)$ for the norm on the left of that estimate. Include the failing entrance. In the following calculation we only use the threshold at indices strictly preceding $l_1$. We use the original active margins, so that $\nu_h\gtrsim\ell^{-2}$ at changes by Step~{\bf 1} of~\autoref{prop:st-log-wall}. For each $k$ write
\begin{equation*}
 Z_k=\ehat_k\vb-\lambda_{\ehat_k}\vb,\qquad
 d_h=\sum_{k,j}\bigl|(Z_k^1(l_h)-Z_k^1(l_{h+1}))(P_{3,1})_j\bigr|.
\end{equation*}
For $D\geq L^8$ we claim the following comparison, uniform in the truncation,
\bel{eq:cheval-transverse}
 \Bigl|\sum_{h\in I}\log\Bigl(1+\frac{a_h}{2\nu_h}\Bigr)
       -\sum_{h\in I}\log\Bigl(1+\frac{d_h}{2\nu_h}\Bigr)\Bigr|
 \lesssim D^{-1/6}\ell^C .
\ee
The same comparison holds for $A_h$ if in $d_h$ we maximize over $b>h$ in place of $h+1$ inside the sum. Here and below $C$ in an exponent denotes a fixed power.

\begin{proof}
The differentiated frame estimate~\eqref{eq:three-frame-derivative} gives
\begin{equation*}
 |\ehat P_{3,1}|\lesssim
 1+\sum_{\widetilde t_i<2+l_1}\bigl(\ell_i+\ell_i^2|u_i|\hder(l_i)\bigr)
 \lesssim D^{1/3}\ell^C ,
\end{equation*}
where the sum uses the original numbering for $i$ and $l_1$ denotes the first time of the restricted portion. Indeed, $|u_i|\lesssim\widetilde t_i^{-1/2}$, $\hder(l_i)\lesssim\widetilde t_i^{5/6}\ell_i^C$ and the total count is polynomial in $\ell$. No derivative at the failing entrance occurs. Set $\Delta_{hb}f=f(l_h)-f(l_b)$. From~\eqref{eq:st-log-signed-rows} we obtain the exact identity
\begin{equation*}
 \sigma_h\ehat_k\mathcal U_{bh}
 =(\Delta_{hb}Z_k^1)P_{3,1}
 +(\Delta_{hb}\vb^1)\bigl(\lambda_{\ehat_k}P_{3,1}+\ehat_k P_{3,1}\bigr).
\end{equation*}
Throughout the observed portion $|\vb^1|\lesssim D^{-1/2}\ell^C$ by the bounds on total velocity and position. Since $|\lambda_{\ehat_k}|\lesssim L\leq D^{1/8}$ and the frame is bounded, the second term is $\Obig(D^{-1/6}\ell^C)$ uniformly in $b$. Taking absolute values or maxima changes the comparison by at most this error per component. The function $x\mapsto\log(1+x/(2\nu_h))$ on $x\geq0$ has Lipschitz constant at most $C\ell^2$. The count of entrances absorbs the remaining factors into a fixed power of $\ell$.
\end{proof}

\paragraph{The loss on the observed portion.}
For consecutive labels in the list the reflection law gives
$\Delta_{h,h+1}Z_k^1=\sigma_h(\ehat_k u_h-\lambda_{\ehat_k}u_h)$ up to rapidly decreasing errors. An intervening reflection at wall $3$ fixes the first velocity component. Here $u_h$ denotes the incoming normal speed with the local numbering. The estimate following~\eqref{eq:three-effective-size} thus gives $d_h\lesssim\xi_L$ up to the same errors. For the maximum over later entrances we can also use $|\mathcal J|+m\lesssim\ell^C$ and telescope the signed differences before estimating. More precisely, setting $N=|I|$, we obtain
\bel{eq:cheval-cost}
 \sum_{h\in I}\log\Bigl(1+\frac{a_h}{2\nu_h}\Bigr)
 \lesssim \sum_{h\in I}\log\Bigl(1+\frac{C\xi_L}{\nu_h}\Bigr)
       +D^{-1/6}\ell^C
 \lesssim N\log(1+C\ell^2\xi_L)+D^{-1/6}\ell^C .
\ee
For $A_h$ the final bound holds with $m\xi_L$ in place of $\xi_L$. In particular both costs are $\Obig(\ell^{\beta/2}(1+\log\ell)^2)+o(1)$. Indeed the observed portion meets $\Obig(1+\log\ell)$ dyadic intervals, each with $\Obig(1+\ell^{\beta/2})$ entrances by Step~{\bf 1} of~\autoref{prop:three-count-growth} and $|u_j|\lesssim\widetilde t_j^{-1/2}$. This proves sublinear loss for $0<\beta<2$ up to the stated first failure.

For $D<L^8$ the total count from the initial slice is $\Obig((\log L)^{1+\beta/2})$. Hence~\autoref{prop:three-initial-jets} applies throughout for large $L$. Its proof gives $\nu_h\gtrsim1$ and~\eqref{eq:three-frame-derivative} gives $|\ehat P_{3,1}|\lesssim\ell^C$. To estimate the consecutive rows, use $|\ehat u_h|\lesssim L|u_h|+\xi_L$ and sum before taking the logarithmic loss. By~\autoref{lem:three-longitudinal}, the sum of the $a_h$ is $\Obig(1)$ since $\sum_h|u_h|\lesssim L^{-1}$ and $m\xi_L=o(1)$. This proves the required bound for the consecutive rows in this range for every fixed $\beta>0$.

\paragraph{A long alternation measured by two transverse derivatives.}
On a portion with no intervening wall $3$, let $p,\ldots,q$ be consecutive changes in $I$, put $n_*=q-p+1\geq2$, and write $v_i=(\vb^1+\vb^2)(l_i)$. At the center define the arrays
\begin{equation*}
 W_{kj}=(\ehat_k u_p-\lambda_{\ehat_k}u_p)(P_{3,1})_j,\qquad
 V_{kj}=(\ehat_k v_p-\lambda_{\ehat_k}v_p)(P_{3,1})_j .
\end{equation*}
The norm of an array is the sum of the moduli of its entries. Both reflections preserve $v_i$ to the accuracy of the reflection law. Applying the affine calculation of~\eqref{eq:st-log-affine} to the speed and its fixed-time derivative therefore gives
\begin{equation*}
 d_h=|W+(h-p)V|+\Obig_N(D^{-N}),\qquad p\leq h\leq q,
\end{equation*}
for every fixed $N>0$. Indeed the errors are summed at most twice over a polynomial number of steps in $\ell$, and multiplication by $\lambda_{\ehat_k}$ costs at most $CL$. The same formula holds on a subinterval starting after wall $3$ with the new incoming velocity and the original frozen row.

Choose a real $\tau\in[p,q]$ minimizing $|W+(\tau-p)V|$ and denote this minimum by $e$. For $p\leq h\leq q$ we have
\begin{equation*}
 \tfrac13\bigl(e+|h-\tau|\,|V|\bigr)
 \leq |W+(h-p)V|\leq e+|h-\tau|\,|V| .
\end{equation*}
Indeed the middle term dominates $e$, and $|h-\tau|\,|V|$ is at most the middle term plus $e$. This comparison keeps the sign of the difference until the location of the minimum has been determined. Put
\begin{equation*}
 \mathcal L_{pq}=
 \sum_{h=p}^q\log\Bigl(1+\frac{e}{2\nu_h}\Bigr)
 +\sum_{h=p}^q\log\Bigl(1+\frac{|h-\tau|\,|V|}{2\nu_h}\Bigr).
\end{equation*}
Since $\log(1+x/3)\geq\frac13\log(1+x)$ for $x\geq0$, we obtain
\bel{eq:cheval-affine}
 \tfrac16\mathcal L_{pq}-\Obig_N(D^{-N})
 \leq\sum_{h=p}^q\log\Bigl(1+\frac{d_h}{2\nu_h}\Bigr)
 \leq\mathcal L_{pq}+\Obig_N(D^{-N}).
\ee
The errors remain rapidly decreasing by the active margins. In particular, with $\nu^*=\max_{p\leq h\leq q}\nu_h$, at least $n_*/4$ indices have $|h-\tau|\geq(n_*-1)/4$. Their contribution to the second sum is at least
\begin{equation*}
 \frac{n_*}{4}\log\Bigl(1+\frac{(n_*-1)|V|}{8\nu^*}\Bigr).
\end{equation*}
Thus even exact cancellation at one entrance leaves a cost proportional to the length of the alternation at the indicated logarithmic scale. The two sums in~\eqref{eq:cheval-affine} keep the actual products at the changes, including their locations relative to the minimum.

\section{Logarithmic derivatives on an alternation of the first two walls}\label{sec:hd-alternation}
\subsection{The two logarithms on an interval of consecutive changes}
We now estimate the loss in~\eqref{eq:cheval-affine} for $\beta>2$ by summing the logarithmic derivatives before taking absolute values. We work on the late portion considered in~\eqref{eq:cheval-transverse}. Split it into dyadic time intervals. On each interval with many entrances the walls alternate and wall $3$ is absent by Step~{\bf 1} of~\autoref{prop:three-count-growth}. The other intervals and a bounded number of end indices per interval cost $\Obig((1+\log\ell)^2)$ in total by~\eqref{eq:cheval-cost}, since there are $\Obig(1+\log\ell)$ intervals. We can therefore work with consecutive changes $p,\ldots,q$ on a single alternation. All quantities below are evaluated at $x_*$ after differentiation at fixed times.

Write $Y_i=2\widetilde H_i=2C_{i-1}C_i$ and freeze $E=E_p$. At these changes $|Y_i|\gtrsim\ell^{-2}$ and $Y_i-2H_i$ is rapidly decreasing by the estimate of the carried coefficient in~\autoref{lem:st-log-actual}. Define
\begin{equation*}
 f_i=E u_p+(i-p)E(\vb^1+\vb^2)(l_p),\qquad
 g_i=E\log|C_i| .
\end{equation*}
Then~\eqref{eq:st-log-traces} gives, for $p\leq i<q$,
\bel{eq:cheval-signed-step}
 Y_{i+1}-Y_i=f_i-u_i g_i+\epsilon_i^*,\qquad
 \sum_{i=p}^{q-1}|\epsilon_i^*|\lesssim D^{-1/2}\ell^C .
\ee
Indeed, the affine velocity law and the constancy of the third row up to rapidly decreasing errors follow from Step~{\bf 3} of~\autoref{lem:st-log-actual}. The provisional polynomial bound for first derivatives suffices when replacing $E_i$ by $E$. In $C_i\mathcal A_i-E_i u_i$ each remaining term in~\eqref{eq:st-transfer-input} contains a speed, and all its other factors are bounded by powers of $\ell$ at the free traces by~\eqref{eq:three-zero-target} and the active margins.

On any two consecutive steps we have the exact identity
\bel{eq:cheval-pair-logs}
\aligned
 u_i g_i+u_{i+1}g_{i+1}
 &=\frac{u_i+u_{i+1}}2\,E\log|C_i C_{i+1}|\\
 &\quad+\frac{u_i-u_{i+1}}2\,E\log|C_i/C_{i+1}| .
\endaligned
\ee
The first logarithm is $\log|\widetilde H_{i+1}|$. The second is the difference of the incoming logarithms of $|T|$ and $|S|$, in the order prescribed by the two walls. There is no evaluation of an inactive logarithm. The coefficient of this difference is constant to rapidly decreasing errors along the alternation. In fact, for any $a<b$ in the interval, substitution of $g_{i+1}=E\log|\widetilde H_{i+1}|-g_i$ gives
\bel{eq:cheval-sum-logs}
 \sum_{i=a}^{b-1}u_i g_i
 =B_{ab}g_a+\sum_{j=a+1}^{b-1} B_{jb} E\log|\widetilde H_j|,
 \qquad B_{jb}=\sum_{i=j}^{b-1}(-1)^{i-j}u_i .
\ee
For $k=b-j$ and $v=(\vb^1+\vb^2)(l_p)$, the affine values of $B_{jb}$ are $-kv/2$ for even $k$ and $u_j+(k-1)v/2$ for odd $k$, up to rapidly decreasing errors. In particular $|B_{jb}|\lesssim |u_j|$ since all incoming speeds are negative and increase up to those errors. The ratio derivative at each pair has thus been replaced by a single incoming derivative and derivatives of products.

\begin{lemma}[Integration of the loss of one derivative along the reference line]
\label{lem:three-radius-division}
In the setting of~\autoref{subsec:three-quadratic} with logarithmic thickness, let $p\geq0$ be fixed. Take $0<\theta<\gamma<2/s-1$ and set $R_{\vS}(t)\coloneqq b_V(t)^\theta$. For any two sufficiently late times $t_a\leq t_b$ on the bootstrap interval one has
\be\label{eq:three-radius-division}
 \int_{t_a}^{t_b}
 \frac{e^{p\hstop(t)}\Kmax(t)^{s-1}}{R_{\vS}(t)}
       \Ucal_{\dom}(t,x_*)\,dt
 \lesssim_{p,s,\theta,\gamma}
 b_V(t_a)^{\gamma-\theta}-b_V(t_b)^{\gamma-\theta}.
\ee
\end{lemma}
\begin{proof}
We have $\Kmax^{s-1}\lesssim(2+t)^{1-1/s}$ and $e^{\hstop}\lesssim\ell_{\log}(t)$. By~\eqref{eq:three-radius-speed},
\be\label{eq:three-radius-slack}
 e^{p\hstop}\Kmax^{s-1}b_V^{1-\gamma}
 \lesssim (2+t)^{1-1/s-(1-\gamma)/2}
           \ell_{\log}(t)^{p+(1-\gamma)\beta/2}\lesssim 1 .
\ee
The power of $2+t$ is strictly negative. By~\eqref{eq:three-radius-pairing} we can therefore bound the integrand by a constant times $-b_V^{\gamma-\theta-1}\del_t b_V$. Integration gives~\eqref{eq:three-radius-division}, also when $t_b$ lies inside a bounce.
\end{proof}

The same distinction between the two powers applies to a cutoff adapted to the growth of the total position. For comparison with the powers in the velocity estimate of~\autoref{sec:linearized-return-maps}, suppose $\hsub(t)\gtrsim t^{1-1/s+\eps}$ and $e^{2\hstop(t)}\lesssim t^{\eps(s-1)/2}$ with $0<\eps<1/s$. With $a_*(t)\coloneqq\|\vatot(t)\|_\infty\lesssim t/\hsub(t)$ and $\|\vbtot(t)\|_\infty\lesssim t^{-(s-1)/s-\eps}$, consider the orders
\bse
\be\label{eq:three-radius-trial}
 K_q^\circ\coloneqq\lfloor M_1t_{2q}^{1/s-\eps}+M_2\rfloor,\qquad
 t_{2q}\leq t<t_{2q+2},\qquad M_1,M_2>0 .
\ee
At an exit we have $a_*(t_{2q})\lesssim K_q^\circ$. Thus a fixed reduction of the radius absorbs the factor $e^{\Cen a_*(t_{2q})}$ at orders comparable to $K_q^\circ$. For the loss of one derivative we obtain
\be\label{eq:three-radius-trial-exponent}
 e^{2\hstop}(K_q^\circ)^{s-1}\lesssim b_V^{-1+\eps_2},
 \qquad \eps_2\coloneqq\frac{\eps(s+1)s}{2(s-1+s\eps)} .
\ee
\ese
Indeed $(1-1/s+\eps)(1-\eps_2)=1-1/s-\eps(s-1)/2$. The radius $b_V^{\eps_2}/\eps_2$ pays for the undivided coefficient. Dividing by this same radius leaves the majorant $-\del_t\log b_V$, whose integral grows without bound as $b_V$ tends to zero. Taking the radius $b_V^\theta$ with $0<\theta<\eps_2$ gives~\eqref{eq:three-radius-division} with $p=2$, $\gamma=\eps_2$ and $K_q^\circ$ in place of $\Kmax$. For example, the comparison $\hcomp(t)\asymp t^{1/2-\eps'}$ and $\fsub(y)\asymp y^{(1-1/s+\eps)/(1/2-\eps')}$ gives $\fsub(\hcomp(t))\asymp t^{1-1/s+\eps}$ when $0<\eps'<1/2$. This comparison alone gives no estimate of the differentiated coefficients. The argument for the logarithmic thickness uses~\eqref{eq:three-radius-slack} directly.

\paragraph{The radius at the orders needed at the last entrance.}
We can decrease the radius further after applying the energy estimates. We fix the observation at $l_j$ and take $m_i$ from~\eqref{eq:three-backward-orders} with the full numbering of the entrances. In the sums below we include the completed reflections and the last entrance $j$, whether or not its exit has been reached. For $\widetilde t_h\geq\sqrt{\widetilde t_j}$ and $h\leq i\leq j$ we have $m_i\lesssim\ell_i^{1+\beta/2}$. With a fixed $p\geq0$ we set
\be\label{eq:three-radius-low}
 q\coloneqq (s-1)(1+\beta/2)+p,\qquad
 A>q+1,\qquad R_{\rm low}(t)\coloneqq b_V(t)\bigl(1+\log(1/b_V(t))\bigr)^A .
\ee
For sufficiently late times this radius is nonincreasing. It is of size $(2+t)^{-1/2+o(1)}$ by~\eqref{eq:three-radius-speed}. Uniformly in the last observed entrance we obtain
\be\label{eq:three-radius-low-sum}
 \sum_{i=h}^j\frac{m_i^{s-1}e^{p\hstop(l_i)}U_i}{R_{\rm low}(l_i)}
 \lesssim \ell_h^{\,1+q-A}.
\ee
Indeed $U_i\lesssim b_V(l_i)-b_V(r_i)$ on each completed reflection. To see this, we use the change $-2u_i$ of the normal velocity up to a rapidly decreasing error, integrate $|\del_t\vb|\lesssim\Ucal_{\dom}$ and apply~\eqref{eq:three-radius-pairing}. The error and the oscillation on the entrance ball are absorbed by the lower bound~\eqref{eq:three-log-speed}. For the last entrance we use only $U_j\lesssim b_V(l_j)$, giving a contribution bounded by $C\ell_j^{q-A}$. Since $1+\log(1/b_V(l_i))\asymp\ell_i$, the other terms are bounded in sum by
\be\label{eq:three-radius-low-integral}
 C\int_0^{b_V(l_h)}\frac{dy}{y(1+\log(1/y))^{A-q}}
 =\frac{C(1+\log(1/b_V(l_h)))^{1+q-A}}{A-q-1}.
\ee
Here the integrand decreases with $y$ for sufficiently small $y$, and the intervals $[b_V(r_i),b_V(l_i)]$ have disjoint interiors. Only reflected passages enter this sum, with the possible exception of the last passage as in~\autoref{lem:weighted-velocity-changes}.

In particular, for any fixed $C_*>0$ we may use the radii
\be\label{eq:three-radius-paid}
 \widehat R_i\coloneqq R_{\rm low}(l_i)+C_*
       \sum_{a=i}^j m_a^{s-1}e^{p\hstop(l_a)}U_a,
 \qquad
 1\leq\frac{\widehat R_i}{R_{\rm low}(l_i)}
 \leq1+C\ell_i^{\,1+q-A}.
\ee
Monotonicity and~\eqref{eq:three-radius-low-sum} give the last inequality. The difference $\widehat R_i-\widehat R_{i+1}$ pays for the shift in~\eqref{eq:three-backward-shift} with the indicated multiplier. We have used the orders required at one fixed observation. At earlier times with $\widetilde t_i<\sqrt{\widetilde t_j}$ we still need the comparison of weights in~\eqref{eq:auxiliary-weight-cost}.

\subsection{Differentiation of the normal velocity}
We separate the remaining terms at wall $1$. As in~\eqref{eq:log-transfer-one}, we put $T=2C_i$, $\tau=\log|T|$ and $E=E_i$ at entry. The spatial part of the increment of $S$ is $2E(u_i/T)$. To separate the two derivatives we write
\be\label{mylocvars}
 2E(u_i/T)=\frac{2}{T}\bigl(Eu_i-u_i E\tau\bigr).
\ee
The incoming $T$ is bounded away from zero. At a free trace where this holds for $S$ as well, the small spatial oscillations allow us to compare the positive sums divided by $\|S\|_\infty,\|T\|_\infty$ with the sums of the corresponding relative derivatives. At wall $1$ the part of the change of $S$ due to spatial derivatives is bounded by $C e^{\hstop(l_i)}(|Eu_i|+|u_i|\,|E\tau|)$. For a fixed spatial field $X$ we have
\be\label{eq:three-radius-differentiated}
 T X\bigl(E(u_i/T)\bigr)
 =X(Eu_i)-(Xu_i)E\tau-u_i X(E\tau)
       -(Eu_i)X\tau+u_i(E\tau)X\tau .
\ee
The derivatives of the coefficients of $E$ are included in $X(Eu_i)$ and $X(E\tau)$. At wall $2$ the spatial calculation interchanges $S$ and $T$, with the algebraic terms as in~\eqref{eq:log-transfer-two}. The estimates above apply to the shift multiplied by $u_i$. The two terms containing $Xu_i$ or $Eu_i$ need a separate estimate. In particular~\eqref{eq:three-radius-low-sum} gives no bound for the positive orders of the inverse coefficient at $\widehat R_i$.

\begin{proposition}[Reduction of the weighted sum to the missing directions at entry]
\label{prop:three-entry-directions}
Consider the vacuum evolution in dimension $3$ on the provisional intervals of~\autoref{subsec:three-quadratic}, with the logarithmic thickness, $\beta>2$, the free bounds~\eqref{eq:three-zero-target} and the bounds~\eqref{eq:velocity-shifts} of that subsection. Use the list of~\autoref{prop:three-functional-growth}, including a possible unfinished last passage. Write $G_i=\log|C_i|$, $Y_{p,i}=\ve_p(l_i)$, $E_i=Y_{3,i}$ and use the full norm $\|\cdot\|_{z_i}$ of order $s$ at $z_i=z(l_i)$ on $\Mcal_{l_i}$. Put
\bel{eq:three-entry-mass}
 \mathfrak m_i=\ell_i^2\mathfrak b_i U_i,\qquad
 \mathcal A_{\rm ent}(t)=\sum_{l_i\leq t}\mathfrak m_i\Lambda_{i,1}.
\ee
At a completed passage set $\mathscr I_i=\{A_i\}$ if $A_i=1,2$ and $\mathscr I_i=\varnothing$ if $A_i=3$. At an unfinished passage take $\mathscr I_i=\{1,2,3\}$ if $A_i=1,2$ and $\mathscr I_i=\{1,2\}$ if $A_i=3$. Then the estimate~\eqref{eq:three-weighted-first-only} is equivalent, uniformly in the observation, to
\bel{eq:three-entry-visible-test}
 \sum_{l_i\leq t}\mathfrak m_i\sum_{p\in \mathscr I_i}\|Y_{p,i}G_i\|_{z_i}=o_L(1).
\ee
Moreover, one has
\bel{eq:three-entry-longitudinal}
 \sum_{A_i=3}\mathfrak m_i\|E_iG_i\|_{z_i}
 +\sum_{A_i=2}\mathfrak m_i U_i\|E_i W(l_i)\|_{z_i}
 \leq o_L(1)\bigl(1+\mathcal A_{\rm ent}(t)\bigr),
\ee
where both sums stop at $t$.
\end{proposition}

\begin{proof}
\noindent{\bf 1.} \emph{The orders admitted at a later entrance.}
Write $N_i=\|\ehat G_i\|_{z_i}$. For every fixed $N>0$ the argument of~\eqref{eq:three-check-order} gives
\bse
\bel{eq:three-entry-cutoff-tail}
 0\leq N_i-\Lambda_{i,1}\lesssim_N\widetilde t_i^{-N}.
\ee
We give the argument in a form that also applies with the reduced bounds at this entrance whenever $z_i\Lambda_{i,*}=o_L(1)$. Under the present full bounds this smallness follows directly from~\eqref{eq:velocity-shifts} and the active margin. Put $A=1-C_i/C_i(x_*)$ and $B=\ehat C_i/C_i(x_*)$. By the proof of~\autoref{cor:log-center-test}, $\|A\|_{z_i}\leq1/2$ for large $L$, $\|B\|_{z_i}$ is polynomially bounded and the tails of $A,B$ above $J_i^*+1,J_i^*$, respectively, are smaller than any prescribed inverse power on increasing $C_N$. Here we use the free entrance tail~\eqref{eq:velocity-full-tail} for orders beyond the cutoff. Expand $\ehat G_i=\sum_{q\geq0}A^qB$. For $q<\lfloor(K_i-1)/(J_i^*+1)\rfloor$, the product of the retained lists has order at most $K_i-2$. In the other terms of these products a discarded factor occurs at least once. Their sum has the required decay since $\sum_{q\geq1}q\,2^{1-q}<\infty$ and we may increase the requested power before multiplying by $\|B\|_{z_i}$. The remaining geometric tail is rapidly decreasing by~\eqref{eq:three-frozen-cutoff-range}. This proves~\eqref{eq:three-entry-cutoff-tail} for the logarithm itself after one derivative. We can therefore differentiate the traces at fixed times using the full lists restricted to the later ball and radius.

For any fixed $a\geq0$, the normal velocity bounds and the logarithmic count give
\bel{eq:three-entry-mass-tail}
 \mathfrak m_j\gtrsim \widetilde t_j^{-1}\ell_j^{2-3\beta},
 \qquad
 \sum_{i\geq j}\ell_i^a\mathfrak m_i\lesssim_a
      \widetilde t_j^{-1}\ell_j^{C_a},
 \qquad
 \sum_i\sqrt{\widetilde t_i}\,\ell_i^a\mathfrak m_i=o_L(1).
\ee
\ese
For the lower bound we use $\mathfrak b_j\gtrsim U_j$ and~\eqref{eq:three-log-speed}. For the sums we apply the dyadic estimate in~\eqref{eq:three-entrance-dyadic} to the weights alone and sum a geometric series. In particular, for fixed $a\geq0$ we obtain
\bel{eq:three-entry-absorb}
 \sum_i\mathfrak m_i\ell_i^a\sum_{j\leq i} U_j N_j
 \leq o_L(1)\bigl(1+\mathcal A_{\rm ent}(t)\bigr).
\ee
Indeed after interchanging the sums the coefficient of $N_j$, divided by $\mathfrak m_j$, is bounded by $C\widetilde t_j^{-1/2}\ell_j^{C_a+3\beta}$. We then use~\eqref{eq:three-entry-cutoff-tail}.

\vskip.2cm
\noindent{\bf 2.} \emph{The contraction of the velocity with the derivative of the position.}
For each fixed reference field $X=\ehat_l$ we obtain
\bse
\bel{eq:three-entry-contraction}
 \|G(\vb,X\va)(l_i)\|_{z_i}
 \lesssim \ell_i^C+\sum_{j<i}U_j N_j .
\ee
In fact, we differentiate the displacement in~\autoref{prop:single-wall-endpoints} at fixed times before pairing it with the reflected velocity. Orthogonality of the reflection cancels its action on the incoming pair. The flight term contains $G(\vb,X\vb)$, which decreases rapidly by the differentiated Hamiltonian constraint at the free trace. The logarithmic displacement contributes
\be
 -u_j X\log\bigl|C_j/u_j\bigr|=Xu_j-u_j XG_j .
\ee
\ese
This calculation is the identity in Step~{\bf 2} of~\autoref{prop:drop-directions} before summation by parts. It uses no restriction on the dimension. The discarded terms have summable norms by the estimates for the free evolution and the differentiated endpoints, with the old cutoff at exit. In particular the free part of the contraction is estimated by integrating the differentiated constraint. All the products can be taken at $z_i$ on $\Mcal_{l_i}$. The initial contraction is bounded since $\vb(t_0)=\Obig(L^{-1})$ and $X\va(t_0)=\Obig(L)$ in the initial norms. The sum of the $Xu_j$ costs at most $C\ell_i^C$ by~\eqref{eq:velocity-free-input} and the logarithmic count. Finally $\|u_j\|_{z_j}\lesssim U_j$ by~\eqref{eq:three-log-speed} and the small positive orders of $u_j$. This proves~\eqref{eq:three-entry-contraction}.

\vskip.2cm
\noindent{\bf 3.} \emph{The two momentum constraints.}
At every free trace the undifferentiated shear and torsion have norms bounded by $C\ell_i^C$ by~\eqref{eq:three-zero-target}, the cutoff estimate~\eqref{eq:velocity-full-tail} and the small positive orders in~\eqref{eq:velocity-shifts}. The same argument bounds the frame and its inverse by a constant. We may thus take the linear combinations $Y_{1,i},Y_{2,i}$ in~\eqref{eq:three-entry-contraction} at the observation. In the first two equations of~\eqref{Jdom} the unweighted derivatives of shear are respectively $Y_{2,i}S+E_iW$ and $E_i\vS_2{}^3$. All weighted derivatives decrease rapidly at the free trace. With $S=\vS_1{}^2$ we obtain
\bse
\bel{eq:three-entry-two-constraints}
 \|(Y_{2,i}S+E_i W)(l_i)\|_{z_i}
 +\|E_i\vS_2{}^3(l_i)\|_{z_i}
 \lesssim \ell_i^C+\sum_{j<i}U_j N_j .
\ee
At wall $3$ we divide the second component by $2C_i$. At wall $2$ we use $Y_{2,i}S=2C_iY_{2,i}G_i$ and multiply by $U_i$. Since $\|C_i^{-1}\|_{z_i}\lesssim\ell_i$, both estimates are covered by
\be
 \mathbf1_{\{A_i=3\}}\|E_iG_i\|_{z_i}
 +\mathbf1_{\{A_i=2\}}U_i\|E_i W(l_i)\|_{z_i}
 \lesssim \ell_i^C\Bigl(1+\sum_{j\leq i} U_j N_j\Bigr).
\ee
\ese
Multiplication by $\mathfrak m_i$ and~\eqref{eq:three-entry-absorb} give~\eqref{eq:three-entry-longitudinal}. At a completed passage the two directions present in~\eqref{eq:spatial-impulse-operator} contribute $o_L(1)$ in total by~\eqref{eq:three-completed-direction} and~\eqref{eq:three-entry-mass-tail}. The two frame comparisons now give
\begin{equation*}
 \sum_i\mathfrak m_i\sum_{p\in \mathscr I_i}\|Y_{p,i}G_i\|_{z_i}
 \lesssim \mathcal A_{\rm ent}(t)+o_L(1),\qquad
 \mathcal A_{\rm ent}(t)\lesssim
 \sum_i\mathfrak m_i\sum_{p\in \mathscr I_i}\|Y_{p,i}G_i\|_{z_i}
 +o_L(1)\bigl(1+\mathcal A_{\rm ent}(t)\bigr).
\end{equation*}
Absorbing the last term proves the equivalence.
\end{proof}
\par

\begin{corollary}[A test using changes of shear and torsion]\label{cor:three-pair-traces}
In the setting of~\autoref{prop:three-pairs}, with the provisional amplitudes of~\autoref{prop:three-first-only}, let $\Delta_j$ denote the change from $l_j$ to $r_j$ on a completed reflection. Set
\bse
\bel{eq:three-pair-trace}
 Z_j=\begin{cases}
  \vS_1{}^3 & (A_j=1),\\
  \vT^1{}_{12} & (A_j=2),\\
  \vT^2{}_{13} & (A_j=3),
 \end{cases}
 \qquad
 D_{A,i}=\sum_{\substack{j<i\\ A_j=A}}\Delta_j Z_j .
\ee
At the time $v$ of observation one has, uniformly on $\Mcal_v$,
\bel{eq:three-pair-observed}
 \begin{aligned}
 \vS_2{}^3(v)-\vS_2{}^3(t_0)
  &=\sum_{\substack{l_i\leq v\\A_i=2}} I_i(v_i)D_{1,i}+o_L(1),\\
 \vT^1{}_{13}(v)-\vT^1{}_{13}(t_0)
  &=\sum_{\substack{l_i\leq v\\A_i=3}} I_i(v_i)D_{2,i}
    -\sum_{\substack{l_i\leq v\\A_i=2}} I_i(v_i)D_{3,i}+o_L(1).
 \end{aligned}
\ee
\ese
In particular, for the first test alone it suffices that $\sum_j\ell_j\mathfrak b_j\|\Delta_j Z_j\|_{L^\infty(\Mcal_{r_j})}=o_L(1)$ over the completed first members of the three pairs observed by $v$. The second test of~\eqref{eq:three-profile-budgets} still includes the current entrance.
\end{corollary}

\begin{proof}
For each of the three components in~\eqref{eq:three-pair-trace} the derivative in~\eqref{eq:spatial-impulse-operator} is $+\ve_{d_j}(l_j) f_j$, with $d_j$ given by~\eqref{eq:three-pair-small}. The algebraic change in~\eqref{eq:upper-transfer} costs at most $C\ell_j U_j(1+\Xi_{\vS}(l_j))$ up to rapidly decreasing errors. Since $f_j=-u_j/C_j$, the velocity derivative costs at most $C\ell_j$. Hence on the exit ball we have
\bse
\be
 \bigl\|\Delta_j Z_j+f_j\ve_{d_j}(l_j)\log|C_j|\bigr\|_\infty
 \lesssim \ell_j+\ell_j U_j(1+\Xi_{\vS}(l_j)).
\ee
We restrict to the ball at observation and sum first over $i>j$. The tail estimate of~\autoref{lem:three-speed-tail} bounds the sum of the absolute values of the later integrals by $C\ell_j\mathfrak b_j$ up to rapidly decreasing errors. Thus the total cost of the replacement is bounded by
\be
 C\sum_j\ell_j^2\bigl(\mathfrak b_j+\mathfrak b_j^2(1+\Xi_{\vS}(l_j))\bigr)=o_L(1)
\ee
\ese
as in Step~{\bf 1} of~\autoref{prop:three-pairs}. Substitution in~\eqref{eq:three-pair-shear} and~\eqref{eq:three-pair-torsion} gives~\eqref{eq:three-pair-observed}. The same tail estimate gives the sufficient condition. Only $I_i(v_i)$ is used on the last passage.
\end{proof}
\par

\begin{corollary}[The nonlinear tests at the center of the entrance balls]\label{cor:three-center-budgets}
In dimension $3$, take the solution, logarithmic thickness and provisional estimates of~\autoref{prop:three-first-only}, with $\Xi_{\vS}=\deltab\hder$. Write $\Lambda_{i,*}$ for~\eqref{eq:log-center-sum}, with $J_i^*=\lceil C_N(1+y_i)\ell_i\rceil$ and $y_i=\va_{\rm tot}^{\text{unit}}(l_i,x_*)$. For the nonlinear continuation conclusion it suffices that the two signed sums in~\eqref{eq:three-pair-observed} be $o_L(1)$ in the supremum norm and that, uniformly up to the observation time $t$,
\bel{eq:three-center-profile}
 \sup_{t_0\leq v\leq t}
 \frac{\ell_{\log}(v)}{\Xi_{\vS}(v)}
 \biggl(\sqrt{2+v}+\sum_{l_i\leq v}
       \frac{\Lambda_{i,*}}{\sqrt{\widetilde t_i}}\biggr)=o_L(1).
\ee
Condition~\eqref{eq:three-center-profile} is equivalent to the second test of~\eqref{eq:three-profile-budgets}. One may alternatively use the single sufficient condition $\sum_{l_i\leq t}\mathfrak m_i\Lambda_{i,*}=o_L(1)$, with $\mathfrak m_i$ as in~\eqref{eq:three-entry-mass}. Both formulations include the last entrance even if no exit has been reached.
\end{corollary}

\begin{proof}
\noindent{\bf 1.} \emph{The orders needed for the wall integral.}
Necessity for the second test follows by restriction. Conversely, taking $v=l_i$ in~\eqref{eq:three-center-profile} gives $\Lambda_{i,*}\lesssim\widetilde t_i^{\alpha+1/2}$ since $\Xi_{\vS}(l_i)\lesssim\widetilde t_i^\alpha$. Hence $z_i\Lambda_{i,*}=o_L(1)$, where $z_i=z(l_i)$. At the free entrance we use the comparison~\eqref{eq:log-center-comparison} before propagating the newly active coefficient. The error in $H_{\rm prof}$ is bounded by $C_N\sum_i\widetilde t_i^{-N-1/2}=o_L(1)$ for $N$ sufficiently large by~\autoref{cor:logarithmic-bounce-count}. The factor $\ell_{\log}(v)/\Xi_{\vS}(v)$ is bounded. This proves the equivalence without a factor $1/|C_i(x_*)|$ in the sum.

\vskip.2cm
\noindent{\bf 2.} \emph{The fixed orders needed for the energy and velocity.}
We choose $p>\max(4,2\alpha+1)$, then $M,m$ and $D_0$ as in~\autoref{cor:active-finite-orders}. The frozen cutoff satisfies $2+l_i\lesssim K_i^2$ by~\eqref{eq:three-frozen-cutoff-range} since $s<2$. The weights of~\eqref{eq:old-block-test}, with $J=\lfloor K_i^{1/4}\rfloor$, satisfy $\chi_k\leq e^{\sigma m}$ for $k<m$. By separating the last derivative, then using Step~{\bf 2} of~\autoref{cor:log-center-test} and the provisional amplitude at the center, we obtain
\bel{eq:three-center-fixed}
 \begin{aligned}
 \sum_{k=1}^{m-1}\chi_k(l_i)[C_i]_{k,z_i}
 &\lesssim_m z_i\|\ehat C_i\|_{G^\infty_{s,z_i|K_i-2}}\\
 &\lesssim_m z_i\bigl(1+|C_i(x_*)|\Lambda_{i,*}\bigr)
 \lesssim_m \widetilde t_i^{-D_0+2\alpha+1/2}
 \lesssim_m \widetilde t_i^{-M}.
 \end{aligned}
\ee
Thus the input~\eqref{eq:active-finite-orders} for the current bounce follows at entry. The estimate~\eqref{eq:velocity-full-tail} up to this entrance uses only earlier bounces. We can now use~\autoref{cor:active-finite-orders} through the observed portion of the current bounce. The first derivative of the active coefficient needed in the wall integral propagates separately by Step~{\bf 1} of~\autoref{prop:three-first-only}. This order of the argument applies successively, starting with the initial free flight. The signed sums give the bounded components by~\autoref{cor:three-pair-traces}. For the single sufficient condition we use Step~{\bf 3} of~\autoref{cor:log-center-test} and the implication from~\eqref{eq:three-weighted-first-only} to~\eqref{eq:three-profile-budgets}.
\end{proof}

\paragraph{The directions to be tested at the center.}
For a scalar $g$ on the entrance ball we write
\bel{eq:three-center-norm}
 |g|_{i,*}=\sum_{k=0}^{J_i^*}\frac{z_i^k}{(k!)^s}
  \Bigl(\sum_{|I|=k}|\ehat_I g(x_*)|^2\Bigr)^{1/2}.
\ee
In particular $\Lambda_{i,*}=\max_l|\ehat_l G_i|_{i,*}$, $G_i=\log|C_i|$. We retain the directions $\mathscr I_i$ of~\autoref{prop:three-entry-directions}.

\begin{corollary}[The remaining directions on the reference line]\label{cor:three-center-directions}
For the vacuum solution with $\beta>2$ and the full provisional bounds of~\autoref{prop:three-entry-directions}, the weighted estimate~\eqref{eq:three-weighted-first-only} is equivalent to
\bel{eq:three-center-directions}
 \sum_{l_i\leq t}\mathfrak m_i
 \sum_{p\in\mathscr I_i}|\overline Y_{p,i}G_i|_{i,*}=o_L(1),\qquad
 \overline Y_{p,i}=\sum_l P_p^l(l_i,x_*)\ehat_l .
\ee
Here one freezes the coefficients of the frame before differentiating. At a completed reflection the only directions to be tested are $p=1$ at wall $1$ and $p=2$ at wall $2$. At an unfinished passage one retains all three directions at walls $1,2$ and the first two at wall $3$.
\end{corollary}

\begin{proof}
The implication from the full estimate follows by restriction and the frame bound. Conversely the full provisional derivative bound gives $z_i\Lambda_{i,*}=o_L(1)$ by expansion of the inverse at the center. By~\eqref{eq:log-center-comparison}, the mass bound~\eqref{eq:three-entry-mass-tail} and the bounded inverse of the frame, we obtain
\bse
\be
 \mathcal A_{\rm ent}(t)\lesssim
 \sum_i\mathfrak m_i\Lambda_{i,*}+o_L(1)
 \lesssim\sum_i\mathfrak m_i\sum_{p=1}^3
        |\overline Y_{p,i}G_i|_{i,*}+o_L(1).
\ee
The difference $Y_{p,i}-\overline Y_{p,i}$ has zero coefficients at the center. Its positive orders there are bounded by $Cz_i\|\ehat P(l_i)\|_{z_i}=o_L(1)$ by the shifted frame bound~\eqref{eq:velocity-shifts} and the tail~\eqref{eq:velocity-full-tail}. Consequently the ordered product rule gives
\be
 |(Y_{p,i}-\overline Y_{p,i})G_i|_{i,*}
 \leq o_L(1)\Lambda_{i,*} .
\ee
\ese
For the omitted directions we now use the completed reflections~\eqref{eq:three-completed-direction} and the constraint estimate~\eqref{eq:three-entry-longitudinal} at wall $3$. Their total cost, including the frame differences, is $o_L(1)(1+\mathcal A_{\rm ent}(t))$ by~\eqref{eq:three-entry-mass-tail}. Absorption proves the converse. The comparison also permits replacing $\overline Y_{p,i}$ by $Y_{p,i}$ in~\eqref{eq:three-center-directions}.
\end{proof}
\par

{\paragraph{Signed sums at the observation time.}
In the torsion estimate the two orders of encounter of walls $2$ and $3$ have opposite signs. We combine them before taking a derivative. For $w\leq v$, let $w_i$ be the last time observed on passage $i$ by $w$. At fixed cuts we define three spatial functions on the ball at observation by
\bel{eq:three-observed-primitives}
 \begin{aligned}
 \mathcal P(w)&=\sum_{l_i\leq w,\,A_i=2} I_i(w_i),&
 \mathcal Q(w)&=\sum_{l_i\leq w,\,A_i=3} I_i(w_i),\\
 \mathcal R(w)&=\sum_{l_i\leq w,\,A_i=3} I_i(w_i)\mathcal P(l_i).
 \end{aligned}
\ee
We use $X=\ve_1(v,x_*)$ and $Y=\ve_2(v,x_*)$ as tangent vectors at the center. For $r_j\leq v$ put $p_j=(\mathcal P(v)-\mathcal P(l_j))(x_*)$ and $\delta_j(v)=(Y-p_jX)f_j$. The scalar $p_j$ is frozen in this derivative.

\begin{lemma}[Delay before the next visit to wall $3$]\label{lem:three-count-delay}
In dimension $3$, take the solution in billiard time, logarithmic thickness with $\beta>2$ and the geometric, velocity and transfer bounds of~\autoref{prop:three-pairs}. Let $i=i_*<\infty$ be the first failure of~\eqref{eq:three-local-count} on the observed prefixes, with its fixed count constant. Let $B\leq\widetilde t_i<2B$ be the dyadic scale and $n$ the number of entrances in this block through $i$. At the center put $s_0=(\vb^1+\vb^2)(l_i)$ and $U=-u_i(x_*)$, where $u_i$ denotes the incoming normal velocity. One has
\bse
\bel{eq:three-delay-size}
 n\gtrsim\sqrt{\xi_L^{-2}+\mathcal V(B)}
   \gtrsim\sqrt{\ell_i},\qquad U\gtrsim n s_0 .
\ee
There is a fixed $c_{\rm alt}>0$ such that the observed entrances $i+q$, $0\leq q\leq c_{\rm alt} n$, alternate between walls $1$ and $2$ and satisfy
\bel{eq:three-delay-speed}
 -u_{i+q}(x_*)\geq U/2 .
\ee
\ese
These conclusions use no upper bound~\eqref{eq:three-zero-target} after the first failure and require no exit from the last observed passage.
\end{lemma}

\begin{proof}
\noindent{\bf 1.} \emph{The normal speed in the current block.}
Only the current count can first fail, since $\mathcal V(B)$ uses strictly earlier blocks. This gives the first inequality in~\eqref{eq:three-delay-size}. The second follows from the radial integration at the end of the proof of~\autoref{prop:three-count-growth}, which uses only positions and velocities. In particular $n$ tends to infinity uniformly with $L$. A block containing a visit to wall $3$ has bounded count by the short interval estimate of~\autoref{lem:weighted-entrances}, as in Step~{\bf 1} of~\autoref{prop:three-count-growth}. Hence the entrances from $p=i-n+1$ to $i$ alternate between walls $1$ and $2$.

Write $U_h=-u_h(x_*)$ in this proof. The reflection law preserves $s_0$ up to rapidly decreasing errors throughout this alternation. We have
\be
 U_p=U+(n-1)s_0+O_N(B^{-N}),\qquad U_p\asymp U .
\ee
For the comparison we recall the part of Step~{\bf 1} of~\autoref{lem:three-speed-ratios} below that concerns values. Put $Z=\va^1+\va^2$ and $z_h=w_{A_h}\cdot\va$. The quantity $(U_h Z+s_0z_h)(l_h)$ changes by $2s_0\log(U_h/|C_h|)$ up to rapidly decreasing errors. Its total change is $O(n s_0\ell_i)$ by the active lower bound,~\eqref{eq:three-log-speed} and the polynomial upper amplitude. The radial bounds give $Z(l_p)\gtrsim B^{1/2-\delta}$ and $s_0B\lesssim Z(l_p)$. Thus $Z(l_i)\asymp Z(l_p)$ by $\del_t Z=s_0$ up to discarded errors. Since $s_0\lesssim U_p$, $n$ is at most a fixed power of $\ell_i$ and the entrance heights are $O(B^{1/6})$, both the total change and the two height terms are $o(U_p Z(l_p))$. This proves the comparison and hence $U\gtrsim n s_0$.

\vskip.2cm
\noindent{\bf 2.} \emph{The outgoing sign at the third wall.}
While the alternation persists, $U_{i+q}=U-qs_0$ up to a rapidly decreasing error in $B$. Indeed the number of terms considered is bounded by a fixed power of $\ell_i$ and all insertion times are at least $B-2$. Choose $c_{\rm alt}$ small enough that $(c_{\rm alt}n+1)s_0\leq U/3$ for large $L$. At any reached exit in this range, the outgoing normal is either $2\vb^1$ or $\vb^2-\vb^1$. Its size is at least $U/2$ by the reflection law. Consequently $|\vb^1|\gtrsim U$ and $|\vb^2|\lesssim|\vb^1|$. With $s=\vb^1+\vb^2$ at that exit, causality gives
\be
 s\vb^3\geq(\vb^1)^2-s\vb^1,\qquad
 0\leq s\lesssim U/n .
\ee
In particular $s>0$ and $\vb^3-\vb^2\gtrsim nU$. The error on the following free flight is negligible compared with $U$ by~\eqref{eq:three-log-speed}. Neither wall $3$ nor the wall just left can have a negative incoming velocity at the next entrance. This proves the induction without assuming the existence of that entrance.
\end{proof}}

\paragraph{The sign at a change of wall.} Beyond the intervals covered by~\autoref{prop:three-both-start} and~\autoref{prop:three-block-entrances}, we seek bounds for the signed sums in~\eqref{eq:three-close-recent} and~\eqref{eq:three-short-var}. We first reduce the continuation and stability tests to the product of shear and torsion at changes of wall (\autoref{prop:three-switch-test} below). We then restrict the sums to comparable entrance times and use cancellations along each alternation to express the remaining terms through earlier entrances (\autoref{cor:three-earlier-products} below). In~\autoref{lem:three-last-extension} below we estimate the product at the last entrance without using the subsequent exit. We compute the two signed sums in~\autoref{subsec:three-first-moments}, remove the common scale of the velocities in~\autoref{subsec:three-remove-scale} and return to the last observed entrance in~\autoref{subsec:three-observed-radius}. At the last observed entrance the derivatives containing the third direction reduce to one row of the signed sum (\autoref{cor:three-last-mixed-row} below). We then use the preceding entrances to estimate the terms with differentiated speeds (\autoref{prop:three-speed-freezing} below). We recover all the derivatives of a given order from one comparison at the first entrance (\autoref{prop:three-inner-response} below). In~\autoref{prop:three-through-three} below we treat a sequence with visits to all three walls. Finally,~\autoref{cor:three-center-products} below reduces the weighted estimate to the signed products at the center of the entrance balls. We assume the rolling lower bound~\eqref{eq:rolling-coefficients} throughout and study its persistence in~\autoref{sec:three-transfers}.

We return to the radii and orders of~\eqref{eq:three-observation-weights}. The norm $\|\cdot\|_j$ is taken on $\Mcal_{l_j}$ at radius $R_j$ and Gevrey order $s_*$. In the list of entrances we omit wall $3$ but include its action in the equations. Let $\mathcal J$ consist of those indices at which the label in the remaining list changes, excluding its first index. We use $\sigma_i=1$ at wall $1$ and $\sigma_i=-1$ at wall $2$. Put
\bel{eq:three-switch-sum}
 H_i=\tfrac14(ST)(l_i),\qquad
 \mathcal L_j=\sum_{\substack{i\in\mathcal J\\i\leq j}}\sigma_i\log|H_i| .
\ee
Here $S=\vS_1{}^2$ and $T=\vT^1{}_{23}$. The prime on $\mathcal L_j$ varies the fields at fixed times with the same indices. In each summand the variation of $\log|H_i|$ is $(S'/S+T'/T)(l_i)$. All terms are restricted to $\Mcal_{l_j}$. The logarithms are needed only at the indicated changes. At such a time the current wall gives one lower bound and the preceding wall gives the other.

We use the two lower bounds at successive entrances. Between these times the inactive coefficient may vanish.

\begin{proposition}[A criterion on the product of shear and torsion at changes of wall]\label{prop:three-switch-test}
In the setting of~\autoref{prop:three-both-start}, use the radii and orders of~\eqref{eq:three-observation-weights}, with no restriction on the number of entrances.
\bei
\item The nonlinear conclusions of~\autoref{prop:three-both-start} hold if, on the bootstrap intervals, one has for some $A$ independent of $j$ and $L$
\bel{eq:three-switch-test}
 \|\mathcal L_j\|_{j,1\leq k\leq J_j}\leq A,\qquad j\in\mathcal J .
\ee
\item On this reference solution, both Gevrey conclusions for the variation follow if, in addition, one has for some fixed $\gamma_1\geq0$
\bel{eq:three-switch-tangent}
 \|\mathcal L_j'\|_{j,1/2;\,0\leq k\leq J_j}
 \leq C_L\varepsilon \widetilde t_j^{\gamma_1},\qquad j\in\mathcal J .
\ee
The radius in the last norm is $R_j/2$. Both tests include a change at the last entrance, even if its exit has yet to occur.
\eei
\end{proposition}

\begin{proof}
\noindent{\bf 1.} \emph{The coefficient carried from the previous entrance.}
Let $b<i$ be consecutive indices in the list without wall $3$, and set $\widetilde C_b=C_{A_b}(l_i)$. Between them there is at most one visit to wall $3$, by the outgoing sign and the free velocity estimate. For the proof of the first assertion we argue up to a first entrance $i$ where $\|\log|C_i|\|_{i,+}>A+1$. At all preceding entrances the exponential series gives
\bse
\be
 \|C_b^{-1}\|_b\lesssim_A\ell_b,\qquad
 \|C_b\|_b\leq e^{A+1}\|C_b\|_\infty .
\ee
Indeed we expand the exponential at its value at each point, using just the positive orders of the logarithm. Step~{\bf 1} of~\autoref{prop:three-short} therefore gives $\|F(l_b)\|_b\lesssim_A(1+b)^{s_*+2}\ell_b^2$ and the same polynomial bound at $R_{i-1}^+$ for $F(l_i)$ with $b$ replaced by $i$. Neither the spatial derivatives of the wall integral at $b$ nor those at wall $3$ contribute to $\widetilde C_b$ by~\eqref{eq:spatial-impulse-operator}. For some fixed $\kappa>0$ we obtain
\be
 \|\widetilde C_b-C_b\|_i
 \lesssim_A \sum_{b\leq h<i} \widetilde t_h^{-1/2}(1+h)^{s_*+2}\ell_h^3
 \lesssim_A \sum_{b\leq h<i}\widetilde t_h^{-\delta-\kappa}.
\ee
\ese
We used~\eqref{eq:three-index-choices}, leaving room for any fixed power of $\ell_h$ by decreasing $\kappa$. The same estimate summed from the start applies to the change of the coefficient $\vS_2{}^3/2$ of wall $3$, since no spatial derivative of a wall integral contributes to it. Its initial value is bounded away from zero and its initial positive orders at $R_i$ cost $\Obig(R_i)$. Thus wall $3$ cannot be the first loss. The same argument applies to the first index of the shortened list. At a change of wall $H_i=C_i\widetilde C_b$, and $|\widetilde C_b|\gtrsim\ell_b^{-1}$ by the preceding estimate.

\vskip.2cm
\noindent{\bf 2.} \emph{The signed sum.}
For each consecutive pair in this list we have the exact identity
\bel{eq:three-switch-identity}
 \sigma_i\log|C_i|=\sigma_b\log|C_b|
 +\mathbf1_{\{i\in\mathcal J\}}\sigma_i\log|H_i|
 +\sigma_b\log|\widetilde C_b/C_b| .
\ee
The middle term is omitted when $A_i=A_b$. Indeed, if the labels differ, $\sigma_i=-\sigma_b$ and $C_i=H_i/\widetilde C_b$. Otherwise $C_i=\widetilde C_b$. Thus even the sequence $2,3,2$ requires no division by the inactive coefficient. By the logarithmic series and Step~{\bf 1}, the sum of the norms of the last terms is $o_L(1)$ by~\eqref{eq:position-count}. At a change $i$ the positive orders through $J_i$ of $\log|C_i|$ therefore cost at most $A+o_L(1)$. At a repeated label we restrict the full bound from the preceding index to the new radius.

\vskip.2cm
\noindent{\bf 3.} \emph{The orders above $J_i$.}
We show at each change that the entire positive sum is at most $A+o_L(1)$ with an error uniform in $i$. At each $x$ consider the list $\mathcal P$ of derivatives of $C_i/C_i(x)$ evaluated at $x$, keeping the denominator fixed. Its constant term is one. Truncate its formal logarithm after degree $J_i$, obtaining $\mathcal Q$ with zero constant term. Products of lists are given by the Leibniz rule for the ordered derivatives. We use the weighted sum of their norms, taking suprema on the ball at each order. The tail of $\mathcal P$ has norm $o_L(1)$ by the bound at $R_{i-1}^+$, the pointwise bound on the inverse and the factor $\exp(-c\ell_i^2)$ from restriction. For the first entrance the initial radius gives the same conclusion. The tail of $\exp\mathcal Q$ is also $o_L(1)$. Indeed, for two or more positive orders $k_1+\cdots+k_r=k$, the Leibniz rule and the weights together give the factor $\binom{k}{k_1,\ldots,k_r}^{1-s_*}\leq k^{1-s_*}$. This uses the order of the fields within each factor, without commuting them. The linear term stops at $J_i$, so the tail costs at most $(J_i+1)^{1-s_*}e^{A+1}$. The two lists agree through $J_i$, so we obtain
\be
 \|\mathcal P\exp(-\mathcal Q)-1\|_i
 \leq e^{A+1}\|\mathcal P-\exp\mathcal Q\|_i=o_L(1).
\ee
Taking the logarithm by its convergent series controls the omitted orders of $\log|C_i|$. At repeated labels the last terms in~\eqref{eq:three-switch-identity} cost $o_L(1)$ in total, so there is no first loss.

\vskip.2cm
\noindent{\bf 4.} \emph{The two derivatives used in the nonlinear estimates.}
Step~{\bf 3} of~\autoref{prop:three-short} and the tail bound~\eqref{eq:last-window} give $\|\ehat^\nu C_i\|_{G^\infty_{s,z(l_i)}}\lesssim_A R_i^{-\nu}\|C_i\|_\infty$ for $\nu=1,2$. On the shrinking ball the oscillation of $C_i$ is exponentially small by the bootstrap bounds. Thus $\|C_i\|_\infty\|C_i^{-1}\|_\infty\lesssim1$. At $z(l_i)$ the geometric series for the inverse and the two quotient rules now give
\be
 \|\ehat^\nu(C_i^{-1})\|_{G^\infty_{s,z(l_i)}}
 \lesssim_A \ell_i R_i^{-\nu},\qquad \nu=1,2 .
\ee
Consequently~\eqref{eq:three-f-shifts} holds directly. Summing its first bound over completed passages gives the quadratic free amplitude by~\eqref{eq:upper-transfer}. The corresponding bounds $\|\ehat^\nu\log|C_i|\|_{G^\infty_{s,z(l_i)}}\lesssim_A R_i^{-\nu}$ give the phase estimate also on the last passage. The argument of~\autoref{subsec:three-continuation} thus gives the nonlinear bounds without requiring~\eqref{eq:three-first-entrance-test}.

\vskip.2cm
\noindent{\bf 5.} \emph{The variation of the signed sum.}
Take any finite prefix and increase $\gamma_1$ if necessary to dominate the fixed polynomial costs below. On this prefix put
\bse
\be
 M=\max_i \widetilde t_i^{-\gamma_1}\|C_i'/C_i\|_{i,1/2}.
\ee
This maximum is finite by~\eqref{eq:position-coarse-variation} and the radius comparison~\eqref{eq:auxiliary-weight-cost}. In~\eqref{eq:three-quotient-variation} the term with $C_i'$ now costs at most $C(A) M \widetilde t_i^{\gamma_1-1/2}\ell_i$. As in the proof of~\eqref{eq:three-short-var}, the frame is estimated first. Restricting from $R_i/2$ to $R_i^+/2$ for the spatial insertion gives
\be
 \|F'(l_i)\|_{G^\infty_{s_*,R_{i-1}^+/2}}
 \leq C(A,L)\varepsilon \widetilde t_i^{\gamma_1}+
  C(A)M \widetilde t_i^{\gamma_1+(s_*+2)\delta}\ell_i^4,\qquad i>1 .
\ee
\ese
Here and below the coefficient of $M$ is independent of $L$. Indeed $f_h'$ contributes a factor $M \widetilde t_h^{\gamma_1-1/2}\ell_h$ in the frame and the differentiated scalar costs at most $C(A)M \widetilde t_h^{\gamma_1+(s_*+1)\delta}\ell_h^3$. The reference and varied errors are summable. We sum the inhomogeneous terms first with their fixed polynomial exponents, then increase $\gamma_1$.

In $\widetilde C_b'-C_b'$ the projection again removes the entire spatial insertion, also when the field is varied. The remaining terms are the variation of $(B_h-\Id)F(l_h)$ and the errors. Using the last estimate, $B_h=e^{f_h L_h}$ and Step~{\bf 1}, we find
\be
 \widetilde t_i^{-\gamma_1}\biggl\|\frac{\widetilde C_b'}{\widetilde C_b}
                       -\frac{C_b'}{C_b}\biggr\|_{i,1/2}
 \leq C(A,L)\varepsilon\!\!\sum_{b\leq h<i} \widetilde t_h^{-\delta-\kappa}
      +C(A)M\!\!\sum_{b\leq h<i}\widetilde t_h^{-\delta-\kappa} .
\ee
For the term containing $C_b'/C_b$ we have used the small relative change of $C_b$ in Step~{\bf 1}. The fixed polynomial forcing fits this estimate after increasing $\gamma_1$ once more. Summing from the start gives $C(A,L)\varepsilon+o_L(1)M$ also for the normalized variation at wall $3$ and at the first index. We may sum before dividing by $\widetilde t_j^{\gamma_1}$ since $\widetilde t_i\leq \widetilde t_j$ for $i\leq j$. In particular the coefficient of $M$ in this sum is bounded by $C(A)\sum_{h}\widetilde t_h^{-\delta-\kappa}\lesssim_A \widetilde t_0^{-\kappa}$ by~\eqref{eq:position-count}.

We differentiate~\eqref{eq:three-switch-identity} at fixed times. By~\eqref{eq:three-switch-tangent} the same bound $C(A,L)\varepsilon+o_L(1)M$ follows through $J_j$ at each change. For the tail of $C_j'/C_j$ we first take the product at the common radius $\min(R_{j-1}^+/2,R_j)$ and then restrict to $R_j/2$. Since $R_{j-1}/R_j\geq(1+j)/j$, the ratio in this last restriction is at most $(1+1/(2j))^{-1}$. The gain $\exp(-c\ell_j^2)$ absorbs the polynomial multiplier of $M$. Repeated labels are handled by the full difference estimate above. Thus $M\leq C(A,L)\varepsilon+o_L(1)M$ independently of the prefix. After absorption the variation of $F$ has polynomial bounds at $R_i/2$. For $k\leq \widetilde t_i^{2\delta}$ the change to $(s,z_2)$ costs at most $(2z_2(l_i)\widetilde t_i^{2\delta B}/R_i)^k$ by~\eqref{eq:three-index-choices}. Higher orders are covered by~\eqref{eq:position-coarse-variation}. Step~{\bf 3} of~\autoref{prop:three-both-start} now gives the assertions for the variation and the two relative velocity estimates.
\end{proof}
\begin{corollary}[Reduction to comparable entrance times on the reference line]\label{cor:three-local-switch}
In~\autoref{prop:three-switch-test} fix $\lambda>1$. Both conclusions still hold if in the respective tests one makes all the following replacements. At each change $j$ one uses
\bse
\bel{eq:three-local-log}
 \sum_{\substack{i\in\mathcal J,\ i\leq j\\\widetilde t_i>\widetilde t_j/\lambda}}\sigma_i\log|H_i|
 \quad\text{and its first variation}
\ee
in place of $\mathcal L_j$ and $\mathcal L_j'$. One evaluates the spatial derivatives only at $x_*$ and replaces the upper order $J_j$ by
\bel{eq:three-local-order}
 \Biggl\lceil
 \frac{c_*\log(2+j+\ell_j)}
 {\log\big(\min(2,R_{j-1}^+/R_j)\big)}
 \Biggr\rceil,\qquad c_*>s_*+8 .
\ee
\ese
Here $R_{j-1}^+=(R_{j-1}+R_j)/2$. If the time interval contains an entrance at wall $3$, the total number of entrances in it is bounded in terms of $\lambda$. Otherwise the walls alternate between $1$ and $2$.
\end{corollary}

\begin{proof}
\noindent{\bf 1.} \emph{The spatial supremum.}
Denote the order in~\eqref{eq:three-local-order} by $m_j$. Since $R_{j-1}^+/R_j\geq1+1/(2j)$, we have $m_j+1\lesssim(1+j)\log(2+j+\ell_j)\leq \widetilde t_j^{2\delta}$ for large $L$. We work as in Step~{\bf 1} of~\autoref{prop:three-switch-test}, up to the first loss of a fixed bound on the positive orders of $\log|C_i|$. At each change both factors in $H_i$ have inverses bounded by $C\ell_i$. At $z(l_i)$ their positive sums are $\Obig(z(l_i)\widetilde t_i^p)$, so their logarithms have polynomial bounds there. At $z_1(l_i)$ the bound for $H_i'/H_i$ follows by multiplication from~\eqref{eq:position-coarse-variation}. For all the indices in~\eqref{eq:three-local-log}, removal of the weights through $m_j+1$ costs at most $\exp(C \widetilde t_j^{2\delta}\log l_j)$. This also absorbs the number of words and of entrances. Apply the mean value inequality to each word on $\Mcal_{l_j}$, of radius at most $C\exp(-c \widetilde t_j^{1/6})$ by~\eqref{eq:prescribed-spatial-radius}. The additional costs are $o_L(1)$ and $C_L\varepsilon$ respectively, with the latter constant covering a possible initial compact interval.

\vskip.2cm
\noindent{\bf 2.} \emph{Restarting the signed identity.}
Let $b$ be the last index outside wall $3$ with $\widetilde t_b\leq \widetilde t_j/\lambda$. Sum~\eqref{eq:three-switch-identity} starting just after $b$, including any change across the lower endpoint. If $b$ does not exist we start as in the proposition. If the preceding positive sums are at most $B_0$, the old term contributes at most $(R_j/R_b)B_0\leq\lambda^{-1/2}B_0$. Choose $B_0$ with $(1-\lambda^{-1/2})B_0>A$. The algebraic changes still cost $o_L(1)$ in total. The tail of the normalized coefficient in Step~{\bf 3} now costs at most
\be
 C(B_0)(1+j)^{s_*+2}\ell_j^3(2+j+\ell_j)^{-c_*}=o_L(1).
\ee
The exponential of the truncated logarithm has tail bounded by $(m_j+1)^{1-s_*}e^{B_0}=o_L(1)$. This rules out a first loss, with the same strict margin through repeated labels.

\vskip.2cm
\noindent{\bf 3.} \emph{The variation and the number of strings.}
Increase $\gamma_1$ to be positive. With $M$ as in Step~{\bf 5}, the old term now costs at most $\lambda^{-\gamma_1}M$ after division by $\widetilde t_j^{\gamma_1}$. For the tail we keep the actual number of insertions in that step. The differentiated scalar at $h$ costs at most $C(B_0)M\widetilde t_h^{\gamma_1}(1+h)^{s_*+1}\ell_h^3$ in the terms containing $M$, by the radius gap at $h$. The variation of the frame costs at most $C(B_0)M\widetilde t_h^{\gamma_1}$ in these terms by summability of $\widetilde t_h^{-1/2}\ell_h$. Summing through $j-1$ and multiplying by the inverse at the common radius gives
\be
 M\leq C(B_0,L)\varepsilon+
 \big(\lambda^{-\gamma_1}+o_L(1)\big)M ,
\ee
since $(1+j)^{s_*+2}\ell_j^5(2+j+\ell_j)^{-c_*}=o_L(1)$. This proves the second assertion.

At wall $3$, $\va^2\leq\rho$ and $\va^3-\va^2\lesssim\rho$, so $\vatot/\rho$ is bounded. The hyperbolic length bound~\eqref{eq:rolling-hyperbolic-length} and $\rho^2\asymp 2+t$ bound the distance to this position by $C_\lambda$ throughout the interval. The normalized total component is therefore bounded there, since it is proportional to the hyperbolic cosine of the distance from the central direction. The backward intervals of~\autoref{lem:weighted-entrances} now have lengths at least $c_\lambda \widetilde t_j$. Partitioning into shorter intervals and counting backwards from the last entrance in each proves the claim, allowing one last incomplete passage. When wall $3$ is absent the incoming and outgoing signs force alternation by~\autoref{prop:moving-entrance}.
\end{proof}

\subsection{Transfer factors at the two walls}
We take one of the strings of~\autoref{cor:three-local-switch} and relabel its entrances from $1$ to $m$. We first use the full dominant transfer, including its algebraic terms. We shall compare it with the solution at fixed times below. We use $S,T$ as in~\eqref{eq:three-switch-sum} and set
\bse
\be
 E=\ve_3,\qquad H=\vT^1{}_{13}-\vT^2{}_{23},\qquad V=\vT^2{}_{13},
 \qquad d=2(\vb^1+\vb^2).
\ee
In the dominant transfer $E,V,\vT_3,d$ are fixed. At local entrance $i$ we have $2C_i=T$ at wall $1$ and $2C_i=S$ at wall $2$. We use the signed transfer factor $g_i=u_i/C_i=-f_i$. Thus $-g_i$ gives the leading value of the wall integral over a complete reflection. By~\eqref{Edom}, \eqref{Sdom}, \eqref{Tdom} and the reflection law, $2u_{i+1}=2u_i+d$ and the changes from one entrance to the next are
\bel{eq:three-physical-step}
\begin{array}{c|ccc}
 &\Delta S&\Delta T&\Delta H\\ \hline
 A_i=1&E g_i+(H+\vT_3)g_i&0&0\\
 A_i=2&0&E g_i-Hg_i-Vg_i^2&2Vg_i .
\end{array}
\ee
\ese
 At wall $2$, $H$ varies affinely from $H$ to $H+2Vg_i$ as a function of the wall integral. Its mean in this variable is $H+Vg_i$. At the last entrance $g_m$ is just a quotient of incoming fields.

\begin{proposition}[Variation of the last transfer factor in terms of the first entrance data]\label{prop:three-impulse-cancellation}
For the transfer~\eqref{eq:three-physical-step} with nonzero $u_i,C_i$, form the finite continued fraction in a formal variable $\zeta$ by
\bse
\bel{eq:three-fraction}
 \Psi_m=g_m,\qquad \Psi_i=g_i+\zeta/\Psi_{i+1}\quad(i<m),\qquad
 \Psi_{1,k}=[\zeta^k]\Psi_1 .
\ee
One can compute $\Psi_{1,0},\ldots,\Psi_{1,m-1}$ directly at the first entrance by~\eqref{eq:three-initial-series} below. Define polynomials by
\be
 D_0=0,\qquad D_1=1,\qquad D_i=g_iD_{i-1}+\zeta D_{i-2}\quad(2\leq i\leq m).
\ee
For $m\geq2$ and any spatial derivative or first variation $X$ at fixed times one has
\bel{eq:three-last-cancellation}
 X\log|C_m|=\frac{Xu_m}{u_m}
 -(-1)^{m-1}[\zeta^{m-1}]D_{m-1}(D_m+\zeta D_{m-2})
       \sum_{k=1}^{m-1}\zeta^k X\Psi_{1,k} .
\ee
In particular, with $G=\sum_{i=2}^m|g_i|$, one has
\bel{eq:three-cancellation-absolute}
 \bigl|X\log|C_m|-Xu_m/u_m\bigr|
 \leq 2\sum_{k=1}^{m-1}\frac{(2G)^{2k-1}}{(2k-1)!}\,|X\Psi_{1,k}|.
\ee
\ese
\end{proposition}

The multiplier in~\eqref{eq:three-last-cancellation} uses only the values of the transfer factors $g_i$. In particular no first variation of an intermediate coefficient occurs on the right. For further spatial derivatives one can differentiate this identity in the given order, so only lower orders fall on the polynomial. We keep the signed expression when the absolute bound would lose a cancellation with $Xu_m/u_m$.

\begin{proof}
\noindent{\bf 1.} \emph{The coefficients at the first entrance.}
Let $\mathcal D=E-(d+\zeta\vT_3)\partial_\zeta$. At entrance $i$, with the fields on the right evaluated there, we have
\bel{eq:three-initial-series}
 \mathcal D\Psi_i=
 \frac{2C_i}{\zeta}\Psi_i(\Psi_i-g_i)+
 \begin{cases}
 -S-(H+\vT_3)\Psi_i-\zeta V,& A_i=1,\\
 -T+H\Psi_i+V\Psi_i^2,& A_i=2
 \end{cases}
 \pmod{\zeta^{m-i}} .
\ee
We verify this from the end, where the congruence is void. Write $Y=\Psi_{i+1}$. In $\mathcal D\Psi_i=Eg_i-(d+\zeta\vT_3)/Y-\zeta\mathcal D Y/Y^2$, the error gains a power of $\zeta$. At wall $1$ substitution of the second equation gives
\be
 Eg_i-S^+ +\frac{2u_{i+1}-d}{Y}
 -\frac{\zeta(H+\vT_3)}{Y}+\frac{\zeta T}{Y^2}-\zeta V ,
\ee
where $S^+$ is the outgoing shear. At wall $2$ substitution of the first equation gives
\be
 Eg_i-T^+ +\frac{2u_{i+1}-d}{Y}
 +\frac{\zeta H^+}{Y}+\frac{\zeta S+\zeta^2 V}{Y^2}.
\ee
These expressions give~\eqref{eq:three-initial-series} by~\eqref{eq:three-physical-step}. Starting with $\Psi_{1,0}=g_1$, comparison at degree $k$ for $0\leq k\leq m-2$ determines $\Psi_{1,k+1}$ from the preceding coefficients and $E \Psi_{1,k}$. Its divisor is $2u_1+(k+1)d=2u_{k+2}$. The incoming fields at the first entrance therefore suffice through spatial order $m-1$. When $X$ varies the frame one differentiates $E$ as well.

\vskip.2cm
\noindent{\bf 2.} \emph{Elimination of the intermediate variations.}
Let $N_i$ satisfy the recurrence for $D_i$ with $N_0=1$, $N_1=g_1$. Multiplication of the matrices $\bigl(\begin{smallmatrix}g_h&\zeta\\1&0\end{smallmatrix}\bigr)$ gives $N_i/D_i$ for the fraction stopped at $i$. Each additional level changes the expansion only from degree $i$ onwards, since the map $Y\mapsto g_h+\zeta/Y$ raises the order of a difference by one. Thus
\bse
\be
 D_i^2 X\Psi_1=D_i XN_i-N_i XD_i\pmod{\zeta^i}.
\ee
For $i$ odd, $D_i$ is monic of degree $(i-1)/2$ and the coefficient of that degree in $N_i$ is the sum of the odd $g_h$ through $i$. For $i$ even, $N_i$ is monic of degree $i/2$ and the coefficient of degree $i/2-1$ in $D_i$ is the sum of the even $g_h$. Both statements follow by induction. Consequently
\be
 [\zeta^{i-1}]D_i^2 X\Psi_1
   =(-1)^{i-1}\sum_{\substack{1\leq h\leq i\\h\equiv i\pmod2}}Xg_h .
\ee
\ese
Subtract the relation at $m-2$ from that at $m$, with the shorter sum empty for $m=2$. The multiplier factors as
\be
 D_m^2-\zeta^2D_{m-2}^2
   =g_mD_{m-1}(D_m+\zeta D_{m-2}).
\ee
Cancel $g_m$ before estimation. The last two polynomial factors have combined degree at most $m-2$, so $X\Psi_{1,0}$ drops out. This proves~\eqref{eq:three-last-cancellation}.

\vskip.2cm
\noindent{\bf 3.} \emph{The factorial.}
In $D_i$ each term comes from covering $2,\ldots,i$ by single indices of weight $g_h$ and adjacent pairs of weight $\zeta$. A choice of the single indices determines the pairs. At degree $m-1-k$ in $D_{m-1}(D_m+\zeta D_{m-2})$ there are $2k-1$ single indices in the two lists together. Counting the lists separately, the sum of the absolute products in either expansion is bounded by the elementary symmetric polynomial of degree $2k-1$ in two copies of $(|g_2|,\ldots,|g_m|)$. Expanding $(2G)^{2k-1}$ gives~\eqref{eq:three-cancellation-absolute}.
\end{proof}

\begin{corollary}[The signed increments within a string of reflections]\label{aux33:cor:three-actual-string}
In the setting of~\autoref{cor:three-local-switch} consider any such string of length $m\geq2$. With local indices let $\sigma_1$ be the sign at the first wall of the string. In the following formula $H_i$ denotes the actual product~\eqref{eq:three-switch-sum}, whereas the right-hand side is computed by~\eqref{eq:three-physical-step} from the first entrance. For $X=\ehat_l$ or the first variation put
\bse
\be
 \gamma_X=\frac{Xu_m}{u_m}-(-1)^{m-1}\frac{XC_1}{C_1}.
\ee
Here $C_1$ is the incoming coefficient at the first entrance of the string. One has at $x_*$
\bel{eq:three-actual-string}
\begin{aligned}
 \sum_{i=2}^m\sigma_i X\log|H_i|
 &=-\sigma_1[\zeta^{m-1}]D_{m-1}(D_m+\zeta D_{m-2})\\
 &\quad\times\sum_{k=1}^{m-1}\zeta^k\big(X \Psi_{1,k}+(2k-1)\gamma_X \Psi_{1,k}\big)
       +\mathcal R_X ,
\end{aligned}
\ee
\ese
where the coefficient is taken in the entire product. Through the orders of~\eqref{eq:three-local-order} at the observation entrance $j$, the remainder in the corresponding norm is $\Obig(\exp(-c \widetilde t_j^{1/6}))$ for spatial differentiation and $\Obig_L(\varepsilon\exp(-c \widetilde t_j^{1/6}))$ for the variation. The string can end at an interrupted passage.
\end{corollary}
\phantomsection\label{rates:use:25211}

\begin{proof}
\noindent{\bf 1.} \emph{Cancellation of the common scale.}
For the dominant transfer $H_i=C_{i-1}C_i$ at every internal change. The sum is therefore $\sigma_m X\log|C_m|-\sigma_1 X\log|C_1|$. Multiplying all $g_i$ by $e^v$ replaces $\Psi_1(\zeta)$ by $e^v\Psi_1(e^{-2v}\zeta)$. Apply Step~{\bf 2} of the preceding proof to differentiation in $v$ at zero. Since the relative derivative of $g_m$ is one, we have
\be
 (-1)^{m-1}[\zeta^{m-1}]D_{m-1}(D_m+\zeta D_{m-2})
       \sum_{k=1}^{m-1}(1-2k)\zeta^k \Psi_{1,k}=1.
\ee
Subtracting $\gamma_X$ times this identity in the expression for $X\log|g_m|$ gives~\eqref{eq:three-actual-string} with zero error.

\vskip.2cm
\noindent{\bf 2.} \emph{Comparison before forming the fraction.}
We compare the physical transfers, so no estimate of an inverse polynomial in $\zeta$ is needed. Put $D=\widetilde t_m$ in local indices, and let $q$ denote the upper order in~\eqref{eq:three-local-order} with the original index $j$. For $h\leq q+m+4$ take at $x_*$
\be
 |f|_h=\sum_{k=0}^h\frac{D^{-Pk}}{k!}\sum_{|I|=k}|\ehat_I f(x_*)| .
\ee
Since $D\asymp_\lambda \widetilde t_j$ and $q+m+4\lesssim D^{2\delta}$, these orders lie below the old cutoff by~\eqref{eq:position-passage}. Choosing $P$ sufficiently large gives polynomial bounds and positive sums $o(D^{-4})$ for the reference fields by the bootstrap bounds at $z$. This leaves a strict margin for division by a speed of size at least $cD^{-5/6}$. The inverse of the active wall coefficient has a polynomial bound by expansion about its value at $x_*$. The norm is submultiplicative and differentiation from $h$ to $h-1$ costs at most $hD^P$.

On each complete passage and the adjoining free flight the error in~\eqref{eq:three-physical-step} is bounded by $C\exp(-cD^{1/6})$ in these norms with the required fixed shifts. Indeed the discarded terms in~\eqref{eq:upper-transfer} keep their exponential weight, and the difference of the incoming and outgoing speeds has inverse bounded by $C D^{5/6}$ in the division of the difference of squares. By~\eqref{eq:position-coarse-variation} and the varied transfer in~\autoref{subsec:three-continuation}, the same error after variation costs at most $C_L\varepsilon\exp(-cD^{1/6}+C_LD^\delta\log D)$. With the unit pointwise normalization of~\autoref{prop:three-uniform-variation} the constants are uniform.

\vskip.2cm
\noindent{\bf 3.} \emph{Iteration of the errors.}
Start with zero discrepancy and decrease $h$ by one per transfer. As long as the discrepancy in the fields is at most $D^{-3}$, subtraction of the two transfers costs a factor $D^C$ by the identity for the difference of two inverses. Thus the discrepancy stays bounded by $\exp(-cD^{1/6}+Cm\log D)$, which improves the assumed bound. For the variation the same linear factor acts on its discrepancy. The extra term is bounded by $D^C$ times the reference discrepancy times the size of the actual variation, by subtracting the linearized maps. Hence the same argument applies with the additional factor $C_L\varepsilon\exp(C_LD^\delta\log D)$. For the finitely many initial scales at fixed $L$ one may increase the constant for the variation. Both factors of $H_i$ have polynomially bounded inverses at internal changes. Returning to the norms in the statement and summing over the selected times costs at most $\exp(C(q+m+1)\log D)$. This proves the claimed error bounds. Only transfers strictly before the last entrance have been compared.
\end{proof}

\begin{lemma}[Ratios of the normal speeds on one alternation]\label{lem:three-speed-ratios}
For a string as in~\autoref{aux33:cor:three-actual-string}, put $D=\widetilde t_m$ in local indices. In this lemma truncate the norms at~\eqref{eq:three-local-order} and use the radius $R_j$ with the original observation index $j$, evaluating all derivatives at $x_*$. Uniformly for $1\leq i\leq m$ one has
\bse
\bel{eq:three-speed-ratios}
 |u_i|\asymp_\lambda |u_m|,\qquad
 \|u_i/u_m\|_{j,+}+\|u_m/u_i\|_{j,+}\lesssim_\lambda\ell_j^{-1}.
\ee
For the first variation, including order zero, one has for some fixed $\gamma_1$
\be
 \|(u_i/u_m)'\|_j+\|(u_m/u_i)'\|_j\leq C_{\lambda,L}\varepsilon D^{\gamma_1} .
\ee
\ese
These bounds hold for the actual speeds and those of the dominant transfer starting from the same first entrance.
\end{lemma}

\begin{proof}
\noindent{\bf 1.} \emph{Comparison before differentiation.}
Let $q$ denote the upper order in~\eqref{eq:three-local-order}. Write $Z=\va^1+\va^2$, $s_0=(\vb^1+\vb^2)(l_1)$, $U_i=-u_i$ at $x_*$ and $z_i=w_{A_i}\cdot\va$. We suppress errors exponentially small in $D^{1/6}$ as in~\autoref{aux33:cor:three-actual-string}. Thus $U_i=U_1-(i-1)s_0$ with $s_0\geq0$. The radial bounds give $\va^3 s_0\lesssim1$, $D\lesssim Z(l_1)\va^3(l_1)$ and $Z(l_1)\gtrsim D^{1/2-\delta}$. Hence $s_0D\lesssim Z(l_1)$ and $Z(l_i)\asymp_\lambda Z(l_1)$, since $\del_t Z=s_0$. On a free flight the expression $U_i Z+s_0z_i$ is constant for the incoming wall. Put $\Xi_i=(U_i Z+s_0 z_i)(l_i)$. Using $z_i+z_{i+1}=Z$ and the displacement formula of~\autoref{prop:single-wall-endpoints} we obtain
\be
 \Xi_{i+1}-\Xi_i=s_0\big(U_i(r_i-l_i)-z_i(l_i)-z_i(r_i)\big)
                   =2s_0\log(U_i/|C_i|).
\ee
The sum of these differences costs $\Obig(m s_0\ell_j)$, and the entrance heights cost $\Obig(s_0 D^{1/6})$ in $\Xi_i$. Both are $o(U_1 Z(l_1))$ since $s_0\leq U_1$ and $m\lesssim D^\delta$. This proves comparability through the last entrance.

\vskip.2cm
\noindent{\bf 2.} \emph{Two scales at the first entrance.}
Write $b=\vbtot(l_1,x_*)$ in this proof and $y=\vatot(l_1,x_*)/\rho(l_1,x_*)$. Apply~\eqref{eq:three-opposite-telescope} to the linear form $2\vbtot+\vb^1$ on the whole preceding history. Each earlier reflection contributes at most $C\sqrt D$ since the product of its entrance time and its incoming speed is bounded by the square root of that time up to a constant. The initial term costs $CL$ and $L\lesssim\sqrt D$. Consequently
\bse
\be
 y\lesssim 1+j+\sqrt D\,b,\qquad
 1\asymp Y\lesssim Z(l_1)b+\va^3(l_1)s_0 .
\ee
For the second inequality use $\vb^3=b-s_0$ at the first entrance. The velocity estimate in Step~{\bf 1} of~\autoref{prop:three-initial-jets} gives $\|u_1\|_{j,+}+\|u_m\|_{j,+}\lesssim R_j$. We use only that step with $\omega_i=1$, whose weights dominate the present ones without any restriction on the number of entrances. We also have
\be
 \|\vbtot(l_1)\|_{j,+}\lesssim (1+j)R_j+R_j^2y\sqrt D/L .
\ee
\ese
Indeed the first derivative costs $C(1+j)$ by the free transport estimate~\eqref{eq:velocity-free-input}. For the second derivatives the normal estimate in Step~{\bf 1} of~\autoref{prop:three-initial-jets} costs an additional factor $Cy$ for the total component, by conversion from the norm associated with $\va^{\text{unit}}$. Taking out two powers of $R_j$ gives the second term.

\vskip.2cm
\noindent{\bf 3.} \emph{Removal of a small normal component.}
We have $Z(l_1)\lesssim\sqrt D$ by the wall inequalities and the radial bound. If $b<cD^{-1/2}$ for sufficiently small fixed $c>0$, then $\va^3(l_1)s_0\gtrsim1$ and Step~{\bf 2} gives $U_1\geq s_0\gtrsim ((1+j)\sqrt D)^{-1}$. The desired bounds follow by expansion about the point values. It remains to consider $b\gtrsim D^{-1/2}$.

In this case $\|\vbtot(l_1)\|_{j,+}\lesssim b/\ell_j$. At the first entrance the Hamiltonian constraint gives
\be
 \frac{s_0}{u_1}=
 \begin{cases}
 u_1/\big(4(\vb^1+\vb^3)\big),&A_1=1,\\
 u_1/(4\vbtot-3s_0),&A_1=2 ,
 \end{cases}
\ee
up to exponentially small errors. Here $s_0$ in a differentiated expression denotes the field at the first entrance. At wall $1$, $s_0(\vb^1+\vb^3)=(\vb^1)^2$ and $s_0\leq2|\vb^1|$, so $\vb^1+\vb^3\geq|\vb^1|/2$ and $b\leq7(\vb^1+\vb^3)$. At wall $2$, $s_0(4b-3s_0)=u_1^2$ and $s_0\leq U_1$ give $s_0\leq b$. The positive sums of both denominators are $\Obig(b/\ell_j)$, since $(m-1)s_0=u_m-u_1$ to the stated accuracy and $2\vb^1$ is either $u_1$ or $s_0-u_1$. By Step~{\bf 1}, $(m-1)s_0/U_1\leq1$ and therefore $(m-1)U_1\lesssim b$ by the constraint. Applying the quotient rule in the norm gives
\be
 (m-1)\|s_0/u_1\|_{j,+}
 \lesssim m R_j/b+m U_1/(b\ell_j)\lesssim\ell_j^{-1}.
\ee
Now $u_i/u_1=1+(i-1)s_0/u_1$. Step~{\bf 1} permits inversion and proves~\eqref{eq:three-speed-ratios}. All divisions in the errors are legitimate through the indicated orders. In fact the inverse of a field with point value bounded below by an inverse polynomial and polynomially bounded coefficients through order $q$ costs at most $\exp(C(q+1)\log D)$ by the finite geometric series for the inverse. This is absorbed by the exponential error since $q\lesssim D^{2\delta}$.

\vskip.2cm
\noindent{\bf 4.} \emph{First variation.}
The estimates for the velocities in Step~{\bf 2} of~\autoref{prop:three-uniform-variation} extend to a polynomial bound $C_L\varepsilon D^{\gamma_1}$ in the present norm. Indeed the reflection product acts on every word with the same operator bound. The initial Gevrey sum is finite at a smaller fixed radius. At an earlier time scale $\widetilde t=2+t$ the energy estimate~\eqref{eq:three-var-energy-all} and the radius gap above the cutoff give~\eqref{eq:position-coarse-variation} in the full norm. For a varied reflection error $\mathcal R'$ the change of weights~\eqref{eq:auxiliary-weight-cost} therefore gives
\be
 \sum_{k\geq0}\frac{\|\ehat^k\mathcal R'\|_\infty}{(k!)^{s_*}}
 \leq C_L\varepsilon \exp\big(-c\widetilde t^{1/6}+C_L\widetilde t^{2\delta}\log t+C_L\widetilde t^{2D_1/B}\big),
\ee
where $D_1$ denotes the exponent of $z_1$, to distinguish it from the time scale $D$. This is precisely the summable estimate in~\autoref{subsec:three-continuation}, before restricting to $k\leq q$. Free dyadic pieces obey the same bound. In the first case of Step~{\bf 3} use the pointwise expansion for $1/u_1$. In the second differentiate the displayed constraint quotient, whose denominator has inverse norm $\Obig(1/b)$. In both cases the differentiated errors remain exponentially small by the same finite series estimate and~\autoref{aux33:cor:three-actual-string}. This proves the variation bound.
\end{proof}

\paragraph{The series in units of the last normal speed.}
We take $v=2u_m$ in the dominant transfer and substitute $\zeta=v^2\xi$ in~\eqref{eq:three-initial-series}. Put $\widehat\Psi_i(\xi)=\Psi_i(v^2\xi)/v$ and $c_k=[\xi^k]\widehat\Psi_1$. Since $v$ depends on space, the operator acting on $\widehat\Psi_i$ on the left becomes
\bse
\be
 vE+(Ev)-\big(d/v+(2Ev+v\vT_3)\xi\big)\partial_\xi .
\ee
On the right the first term becomes $2C_i\widehat\Psi_i(\widehat\Psi_i-g_i/v)/\xi$, and we substitute $\Psi_i=v\widehat\Psi_i$ and $\zeta=v^2\xi$ in the remaining terms. Thus the divisor in the equation for $c_{k+1}$ is
\bel{eq:three-scaled-divisor}
 \frac{2u_1+(k+1)d}{v}=\frac{u_{k+2}}{u_m},\qquad 0\leq k\leq m-2 .
\ee
\ese
By~\autoref{lem:three-speed-ratios} all these divisors and their inverses have bounded norms through~\eqref{eq:three-local-order}, independently of $m$. Also $(m-1)d/v=1-u_1/u_m$. The differentiated field in the recurrence is now multiplied by $v$. At the last entrance $g_m/v=1/(2C_m)$, so there is no separate logarithmic derivative of a small normal speed in the normalized version of~\eqref{eq:three-last-cancellation}.

For clarity, let $\widetilde D_i$ be the polynomials of~\autoref{prop:three-impulse-cancellation} with $g_i$ replaced by $g_i/v$ and $\zeta$ by $\xi$. With $\tau_m=(-1)^{m-1}$ the signed expression in~\eqref{eq:three-actual-string}, before the error, is exactly
\bel{eq:three-scaled-expression}
 -\sigma_1[\xi^{m-1}]\widetilde D_{m-1}(\widetilde D_m+\xi\widetilde D_{m-2})
 \sum_{k=1}^{m-1}\xi^k\big(Xc_k-(2k-1)\tau_m c_k\,X\log|C_1|\big).
\ee
Indeed $c_k=v^{2k-1}\Psi_{1,k}$, and the polynomial coefficient multiplying $Xc_k$ is homogeneous of degree $2k-1$ in the scaled transfer factors $g_i/v$. If the first entrance itself counts as a change in~\eqref{eq:three-local-log}, we replace $X\log|C_1|$ in~\eqref{eq:three-scaled-expression} by $-X\log|\widetilde C_b|$, with $b$ the preceding index in~\eqref{eq:three-switch-identity}. This adds precisely $\sigma_1 X\log|H_1|$ by~\eqref{eq:three-last-cancellation} applied to a common rescaling, as in Step~{\bf 1} of~\autoref{aux33:cor:three-actual-string}. A string with just one entrance contributes only this first change, if present.

\paragraph{Derivatives of the last coefficient.}
We can remove even the factor $1/C_m$ before applying further derivatives. Write $\mathcal C=C_1$ for an internal sum and $\mathcal C=1/\widetilde C_b$ when the first change is included. In this calculation put $Z=C_m \mathcal C^{-\tau_m}$, so the signed sum of logarithms is $\sigma_m\log|Z|$ for the dominant transfer. Let $P_X$ denote the sum over $k$ in~\eqref{eq:three-scaled-expression} with $\mathcal C$ in place of $C_1$. Since $\widetilde D_m=\widetilde D_{m-1}/(2C_m)+\xi\widetilde D_{m-2}$, we obtain the linear identity
\bel{eq:three-affine-last}
 X Z=-\tau_m[\xi^{m-1}]\widetilde D_{m-1}
 \Big(\frac{\mathcal C^{-\tau_m}}{2}\widetilde D_{m-1}
      +2\xi Z\widetilde D_{m-2}\Big)P_X .
\ee
All polynomial coefficients multiplying $1$ and $Z$ are determined before the last entrance. Given $Z(x_*)$, differentiation of~\eqref{eq:three-affine-last} by an ordered sequence of $k-1$ spatial fields determines the derivatives of order $k$ using derivatives of $Z$ only through order $k-1$. For the first variation we take $X$ to be that variation and then apply the spatial derivatives. In particular no derivative of $1/C_m$ at the prospective first loss occurs in either calculation.

\begin{lemma}[A polynomial bound for the inverse matrix on an alternation]\label{lem:three-moment-inverse}
Use the dominant transfer and the scaled fraction above, with $m\geq4$ and $p_0=\lfloor(m-2)/2\rfloor$. Use either absolute values at $x_*$ or the truncated norm of~\autoref{lem:three-speed-ratios}, with order zero included. For any constant $r$ with $\sqrt r\geq1+\sum_{i=2}^{m-1}\|g_i/v\|$, the matrix with entries $\mathcal M_{ab}=r^{m-2-a-b}c_{m-1-a-b}$, $1\leq a,b\leq p_0$, is invertible and one has
\bel{eq:three-moment-inverse}
 \sum_{a,b=1}^{p_0}\|(\mathcal M^{-1})_{ab}\|\leq e^2\sqrt r .
\ee
At order zero one can take $\sqrt r=C_\lambda m\ell_j$. Up to a first loss of a fixed bound on the positive orders of the logarithm of the incoming coefficient, the same choice with an adjusted constant works in the truncated norm, including at the prospective first loss.
\end{lemma}

\begin{proof}
\noindent{\bf 1.} \emph{Orthogonality.}
For polynomials of degree at most $p_0$ consider the symmetric form $[\,\xi^{m-1}\,]\widehat\Psi_1 P Q$. Take $W_h=\xi^h\widetilde D_{m-1-2h}$ for $0\leq h\leq p_0$. We claim that
\bse
\be
 [\xi^{m-1}]\widehat\Psi_1 W_h W_k
   =(-1)^m\mathbf1_{\{h=k\}}\,v/g_{m-2h}.
\ee
Indeed put $i=m-1-2h$ and let $\widetilde N_i$ be the corresponding numerator. The determinant of two successive fractions gives
\be
 \widehat\Psi_1\widetilde D_i-\widetilde N_i
   =\frac{(-1)^{i+1}\xi^i}{\widetilde D_{i+1}(0)}
       \pmod{\xi^{i+1}} .
\ee
\ese
For $k\geq h$ multiply by $\xi^{k-h}\widetilde D_{m-1-2k}$ and take degree $i$. The numerator product has degree at most $i-1$, and the displayed leading term contributes only at $h=k$. This proves the claim, including $i=1$.

\vskip.2cm
\noindent{\bf 2.} \emph{The inverse.}
The polynomials with $h\geq1$ are a triangular basis of the polynomials vanishing at zero, since $\widetilde D_i(0)\ne0$. Let $\mathbf d_h$ have entries $r^{a-(m-2)/2}[\xi^a]W_h$ for $1\leq a\leq p_0$. In particular $\mathbf d_h^{\mathsf T}\mathcal M\mathbf d_k=(-1)^m\mathbf1_{\{h=k\}}v/g_{m-2h}$ for $h,k\geq1$. Inverting in this basis gives
\be
 \mathcal M^{-1}=(-1)^m\sum_{h=1}^{p_0}(g_{m-2h}/v)\,\mathbf d_h\mathbf d_h^{\mathsf T}.
\ee
For $i=m-1-2h$ the sum of the norms of the entries is bounded by the coefficient sum of $\widetilde D_i$ weighted by $r^{-(i-1)/2}$ at $r$. Each single index in Step~{\bf 3} of~\autoref{prop:three-impulse-cancellation} costs $\|g_l/v\|/\sqrt r$ and each pair costs one. Thus this sum is at most $\prod_{l=2}^i(1+\|g_l/v\|/\sqrt r)\leq e$. The norm bound follows by submultiplicativity. The stated choices of $r$ follow from~\autoref{lem:three-speed-ratios}, the rolling lower bound and Step~{\bf 1} of~\autoref{prop:three-switch-test}, using the comparison of~\autoref{aux33:cor:three-actual-string} at earlier entrances.
\end{proof}

\section{Signed sums at earlier entrances}\label{sec:hd-signed}
\subsection{Signed sums and derivatives at earlier entrances}
\label{subsec:three-earlier-products}

\begin{lemma}[Cancellation of the term proportional to the last coefficient]\label{lem:three-mean-scale}
With the notation of~\eqref{eq:three-affine-last}, set $\bar g=1$ for $m=2$ and otherwise put
\bel{eq:three-mean-scale}
 \log \bar g=\frac1{m-2}\sum_{i=2}^{m-1}\log|g_i/v| .
\ee
The coefficient multiplying $Z$ in~\eqref{eq:three-affine-last} equals $2(m-2)(X\log \bar g+\tau_m X\log|\mathcal C|)$. For $X=\ehat_l$ or the first variation one has
\bse
\bel{eq:three-centered-variation}
 \frac{X(\bar g\, C_m)}{\bar g}
   =\frac{(-1)^m}{2}[\xi^{m-1}]\widetilde D_{m-1}^{\,2}
     \sum_{k=1}^{m-1}\xi^k\big(Xc_k+(2k-1)c_k X\log \bar g\big).
\ee
For the signed sum one recovers
\bel{eq:three-centered-return}
 X\log|Z|=\frac{X(\bar g\, C_m)}{\bar g\, C_m}-X\log \bar g-\tau_m X\log|\mathcal C|.
\ee
\ese
In the truncated norms of~\autoref{lem:three-speed-ratios}, the positive orders of $\log \bar g$ are bounded by the maximum of the corresponding norms of the earlier $\log|C_i|$ plus $\Obig_\lambda(\ell_j^{-1})$. For their first variations, including order zero, the same comparison holds with remainder $C_{\lambda,L}\varepsilon \widetilde t_j^{\gamma_1}$.
For $m\geq3$ write $B_m(X)=X\log|\bar g C_m|$, the right-hand side of~\eqref{eq:three-centered-variation} divided by $C_m$. Normalize the factors at each wall by the first factor of the same parity from index $2$ onwards. With $b(i)=2$ for even $i$ and $b(i)=3$ for odd $i$, put
\bse
\bel{eq:three-parity-normalization}
 g_i^{\mathrm{rel}}=\frac{g_i}{g_{b(i)}}\quad (i\geq2),\qquad
 \xi_0=-\frac{c_1}{c_2},\qquad
 \mathcal F(\xi)=\frac{\widehat\Psi_1(\xi_0\xi)-c_0}{\xi_0 c_1\xi}
              =1-\xi+O(\xi^2).
\ee
Use absolute values at $x_*$ or a common submultiplicative norm of the truncated lists of derivatives there. Let $G_{\rm even}$ and $G_{\rm odd}$ be the sums of $\|g_i^{\mathrm{rel}}\|$ over the two parities from $2$ to $m$. For any derivation $X$ of the fields set
\bel{eq:three-parity-remainder}
 \mathcal E_m(X)=\sum_{k=2}^{m-2}
 \frac{(4G_{\rm even}G_{\rm odd})^k}{(k!)^2}
 \bigl\|[\xi^k]X\log\mathcal F\bigr\| .
\ee
Then, with $\epsilon_i=(-1)^i$ and $\bar\epsilon=(m-2)^{-1}\sum_{i=2}^{m-1}\epsilon_i$, one has
\bel{eq:three-parity-centered}
 \Bigl\|B_m(X)-\frac{\epsilon_m-\bar\epsilon}{2}X\log|g_3/g_2|\Bigr\|
 \leq 3\mathcal E_m(X),\qquad
 \max_{2\leq i\leq m}\bigl\|X\log|g_i^{\mathrm{rel}}|\bigr\|\leq 2\mathcal E_m(X).
\ee
\ese
The second estimate controls every earlier entrance with the same constant. The sum is empty for $m=3$.\par
\end{lemma}

\begin{proof}
\noindent{\bf 1.} \emph{Differentiation at fixed constant coefficient.}
Write $D=\widetilde D_{m-1}$. For any polynomial $Q$ of degree at most $\lfloor(m-2)/2\rfloor$, Step~{\bf 1} of~\autoref{lem:three-moment-inverse} gives
\bel{eq:three-moment-functional}
 [\xi^{m-1}]\widehat\Psi_1 DQ=(-1)^m 2C_m\,Q(0)/D(0).
\ee
Indeed $Q-DQ(0)/D(0)$ belongs to the span of the $W_h$ with $h\geq1$. For $m=2,3$ the same formula follows directly from the fraction. Multiply every $g_i/v$ by a common positive field $f$. Then $\widehat\Psi_1$ becomes $f\widehat\Psi_1(\xi/f^2)$, $D$ becomes $f^{m-2}D(\xi/f^2)$ and $2C_m$ becomes $2C_m/f$. Take $Q=D$ in the scaled identity and differentiate. By~\eqref{eq:three-moment-functional} each derivative falling on the scaled polynomial contributes the logarithmic derivative of its constant coefficient times the right-hand side. On cancelling the common scale we obtain
\be
 XC_m-C_m X\log f
 =\frac{(-1)^m}{2}[\xi^{m-1}]D^2
  \sum_{k=1}^{m-1}\xi^k\big(Xc_k-(2k-1)c_k X\log f\big)
  +2C_m X\log|f^{m-2}D(0)|.
\ee
The constant term of the differentiated fraction drops out since $\deg D^2\leq m-2$. Taking $f=|\mathcal C|^{\tau_m}$ gives the stated coefficient of $Z$ after multiplication by $\mathcal C^{-\tau_m}$. Taking $f=1/\bar g$ makes the last term vanish identically, since $|D(0)|=\bar g^{m-2}$.

\vskip.2cm
\noindent{\bf 2.} \emph{Return to the original variables.}
Equation~\eqref{eq:three-centered-return} follows by logarithmic differentiation. In~\eqref{eq:three-mean-scale} each summand is $\log|u_i/u_m|-\log|2C_i|$. The triangle inequality and~\autoref{lem:three-speed-ratios} give the claim, also after variation. We may apply the identity before taking any further spatial derivatives. In particular we need neither a bound on a product of inverses nor a derivative of $C_m$ on the right of~\eqref{eq:three-centered-variation}.

\vskip.2cm
\noindent{\bf 3.} \emph{Cancellation between the two terms in~\eqref{eq:three-centered-variation}.}
The multiplier of $X\log\bar g$ on the right of~\eqref{eq:three-centered-variation} after division by $C_m$ equals $2m-3$, as follows by comparing the coefficients of $X\log f$ in Step~{\bf 1}. We eliminate it before taking norms. Since $v=2u_m$, we have
\bse
\bel{eq:three-centered-average}
 B_m(X)=-X\log|g_m|+\frac1{m-2}\sum_{i=2}^{m-1}X\log|g_i|.
\ee
Thus a common change of scale cancels. Replacing $g_i$ by $g_i^{\mathrm{rel}}$ subtracts exactly the parity term in~\eqref{eq:three-parity-centered}. The first two coefficients give $c_1=v/g_2$ and $\xi_0=g_2g_3/v^2$. By substitution in~\eqref{eq:three-fraction}, $\mathcal F$ is the reciprocal of the fraction starting at $g_2^{\mathrm{rel}}$ with variable $\xi$. Write $D_{a:b}$ for the polynomial obtained by covering $a,\ldots,b$ with single indices of weight $g_i^{\mathrm{rel}}$ and adjacent pairs of weight $\xi$, with value $1$ for an empty interval. For $3\leq h\leq m$ put $P=D_{2:h-1}$. Stopping the fraction at $h-1$ gives
\be
 P\mathcal F=D_{3:h-1}+O(\xi^{h-2}).
\ee
\ese
Let $Y_i=-X\log|g_i^{\mathrm{rel}}|$. Applying~\eqref{eq:three-last-cancellation} to the normalized factors gives the first identity below. For the second we differentiate the identity $[\xi^{h-2}]P^2\mathcal F=(-1)^h/g_h^{\mathrm{rel}}$ as in Step~{\bf 1}. We obtain
\bse
\be
 Y_h=(-1)^h[\xi^{h-2}]P(D_{2:h}+\xi D_{2:h-2})X\mathcal F ,
\ee
\be
 Y_h+2\sum_{i=2}^{h-1}Y_i=(-1)^h g_h^{\mathrm{rel}}[\xi^{h-2}]P^2 X\mathcal F .
\ee
\ese
These polynomial identities use only the continued fraction. In the second one we have used $P(0)=\prod_{i=2}^{h-1}g_i^{\mathrm{rel}}$. Since $X\mathcal F=\mathcal F X\log\mathcal F$ and $X\log\mathcal F$ starts in degree $2$, we can replace $P\mathcal F$ by $D_{3:h-1}$ in both identities. At $h=m$, eliminating the sum gives
\bel{eq:three-centered-polynomial}
 B_m(X)-\frac{\epsilon_m-\bar\epsilon}{2}X\log|g_3/g_2|
 =(-1)^m[\xi^{m-2}]D_{3:m-1}
 \Bigl(D_{2:m}+\frac{m-1}{m-2}\xi D_{2:m-2}\Bigr)X\log\mathcal F .
\ee
In either product the coefficient paired with degree $k$ uses $k$ single indices of each parity. Indeed the two intervals together contain equally many even and odd indices, and each pair removes one of each. Each index can occur twice. The sum of the norms is therefore at most $(2G_{\rm even})^k(2G_{\rm odd})^k/(k!)^2$ for each product before its scalar multiplier. Since $(m-1)/(m-2)\leq2$, this proves the first bound. Applying the same count to $Y_h$ proves the second, without summing bounds over $h$.
\end{proof}

\paragraph{Separation of the angular derivative.}
We next estimate the signed expression in~\eqref{eq:three-centered-variation} in the original variables. We use $H_1=(ST)(l_1)/4$ without taking its logarithm. At the internal changes $H_i=C_{i-1}C_i$ for $2\leq i\leq m$. Multiplying the change of the opposite coefficient in~\eqref{eq:three-physical-step} by $C_i$ gives a term $Eu_i/2$ from the numerator. Since $2u_{i+1}=2u_i+d$, the difference $Eu_i-u_i E\log d$ is independent of $i$. We keep the other term with the derivative of the denominator. For $1\leq i<m$ we obtain
\bse
\bel{eq:three-product-error}
 H_{i+1}-H_i=\tfrac12\omega_E+\mathcal R_i,\qquad
 \mathcal R_i=\tfrac12 u_i
 \big(\alpha_i-E\log|C_i/d|\big),\quad
 \alpha_i=
 \begin{cases}
 H+\vT_3,& A_i=1,\\
 -H-Vg_i,& A_i=2 .
 \end{cases}
\ee
Here the unindexed $H$ is evaluated before the reflection. Summation gives
\bel{eq:three-product-affine}
 H_i=p_i+\sum_{h=1}^{i-1}\mathcal R_h,\qquad
 p_i=H_1+\frac{i-1}{2}\omega_E,\qquad \omega_E=Eu_1-u_1 E\log d .
\ee
\ese
We verify $d>0$ at the reference point and estimate $\omega_E$ in~\autoref{lem:three-angular-transport} below. The dependence of $p_i$ on $i$ is affine even after spatial differentiation or variation.

On comparable time intervals as in~\autoref{lem:three-speed-ratios} we can estimate the mean in the third frame direction in~\eqref{eq:three-centered-average} on the entire alternation. By~\eqref{eq:three-product-error}, $u_h E\log|g_h|=2(H_{h+1}-H_h)-u_h\alpha_h$. Thus, for $m\geq3$, subtraction of the constant $H_2$ and summation by parts give
\bse
\bel{eq:three-centered-direction}
\begin{aligned}
 &(m-2)u_m\bigl(B_m(E)+E\log|g_m|\bigr)+u_m\sum_{h=2}^{m-1}\alpha_h\\
 &\quad=2\frac{u_m}{u_{m-1}}(H_m-H_2)
 +2\sum_{h=3}^{m-1}\Bigl(\frac{u_m}{u_{h-1}}-\frac{u_m}{u_h}\Bigr)(H_h-H_2).
\end{aligned}
\ee
At $x_*$ the ratios increase to one. In the truncated norm of~\autoref{lem:three-speed-ratios} their total variation is also bounded, since each difference is $(d/(2u_m))(u_m/u_{h-1})(u_m/u_h)$ and $(m-1)d/(2u_m)=1-u_1/u_m$. Consequently
\bel{eq:three-centered-mean-control}
 \bigl\|u_m\bigl(B_m(E)+E\log|g_m|\bigr)\bigr\|
 \lesssim_\lambda
 \frac{\max_{2\leq h\leq m}\|H_h-H_2\|}{m-2}
 +\|u_m\|\max_{2\leq h<m}\|\alpha_h\|.
\ee
\ese
With the free bounds~\eqref{eq:three-zero-target} the right-hand side at $x_*$ is at most $C_\lambda\ell_j^C/(m-2)$. If the last exit has been reached,~\eqref{eq:three-completed-direction} and~\eqref{eq:three-log-speed} give $|B_m(E)|\lesssim_\lambda\sqrt D\,\ell_j^C$ with $D=\widetilde t_j$. For an interrupted bounce the mean has the same estimate, but the last derivative $E\log|g_m|$ must be recovered from incoming data. We give the range obtained from these data in~\autoref{cor:three-mean-extension} below.\par
\begin{proposition}[Signed sums of the product of shear and torsion on an alternation]\label{prop:three-affine-product}
Use~\eqref{eq:three-product-affine} on a string of length $m\geq2$ with nonzero products $H_2,\ldots,H_m$ at $x_*$. Take the norm of~\autoref{lem:three-speed-ratios} at $x_*$ through~\eqref{eq:three-local-order}, at radius $R_j$ for the reference fields and $R_j/2$ for the varied fields. Put
\be
 c=\min_{2\leq i\leq m}|H_i(x_*)|,\qquad
 \mathcal D=\frac1c\sum_{i=1}^{m-1}\|\mathcal R_i\|,\qquad
 A=\max_{2\leq i\leq m}\frac{\|p_i\|_+}{|H_i(x_*)|}+\mathcal D .
\ee
For $2\leq b\leq m$ the following estimates are uniform in $m$ and the truncation order.
\bse
\bel{eq:three-product-bv}
 \bigg\|\sum_{i=2}^b\sigma_i\log|H_i|\bigg\|_+
 \leq C_{s_*}(A)\big(A(1+\mathcal D)+\mathcal D\big),
\ee
\bel{eq:three-product-bv-var}
 \bigg\|\sum_{i=2}^b\sigma_i\frac{H_i'}{H_i}\bigg\|
 \leq \frac{C_{s_*}(A)}{c}(1+\mathcal D)
 \bigg(\max_{2\leq i\leq m}\|p_i'\|+
 \max_{2\leq l\leq m}\bigg\|\sum_{\substack{1\leq h<l\\l-h\ {\rm odd}}}\mathcal R_h'\bigg\|\bigg).
\ee
\ese
The bound~\eqref{eq:three-product-bv-var} also holds for the left-hand side of~\eqref{eq:three-product-bv} if one replaces $\|p_i^\prime\|$ and the norm of the sum of $\mathcal R_h^\prime$ by the positive orders of the corresponding unvaried quantities. No constant depends on the signs of the products.
\end{proposition}
The affine comparison~\eqref{eq:three-product-affine} uses only earlier coefficients, so the estimate requires no derivative of $C_m$.

\begin{proof}
\noindent{\bf 1.} \emph{Variation in the entrance index.}
For a sequence we write $\operatorname{Var}$ for the sum of the norms of its successive differences. An affine function in $i$ with values in a normed space, divided by a scalar affine function nonzero at the indices considered, has variation bounded by a universal constant times its maximum norm on any interval of indices. For scalars, the quotient is monotone on either side of its possible pole, with at most one jump across the pole. For vectors, the coefficients span a space of dimension at most two. Choose unit vectors in this space maximizing the absolute determinant in any fixed coordinates. By replacement of one column the coordinates in this basis have norm at most one as linear functionals, so the scalar bound suffices.

Partition the indices into consecutive intervals by stopping before the sum of $\|\mathcal R_i\|/c$ over internal steps would exceed $1/2$. Counting each separating step with the preceding interval gives at most $1+2\mathcal D$ intervals. On $[a,b]$ let $\omega$ be the internal sum and put
\be
 H_i^{\mathrm{aff}}=p_i+H_a-p_a,\qquad d_i=H_i^{\mathrm{aff}}(x_*),\qquad
 Y_i=H_i/H_i(x_*)-1.
\ee
By~\eqref{eq:three-product-affine}, $\|Y_i\|\leq A$ even at $i=m$. Also $|d_i|\geq c/2$ and $H_i-H_i^{\mathrm{aff}}$ has supremum and variation at most $c\omega$. By the quotient estimate, $c/d_i$ has bounded variation and $(H_i^{\mathrm{aff}}-d_i)/d_i$ has variation $\lesssim A+\omega$, since $|H_i(x_*)/d_i|\leq2$. The supremum and variation of $(H_i-H_i^{\mathrm{aff}})/d_i$ are $\Obig(\omega)$. Dividing $H_i/d_i$ by its constant term, of modulus at least $2/3$, therefore gives $\operatorname{Var}Y\lesssim A+\omega$. Summing, including jumps between intervals, gives
\be
 \operatorname{Var}Y\lesssim A(1+\mathcal D)+\mathcal D,\qquad
 \operatorname{Var}\big(c/H_i(x_*)\big)\lesssim1+\mathcal D .
\ee

\vskip.2cm
\noindent{\bf 2.} \emph{The two signed sums.}
On lists of derivatives with zero constant term and norm at most $A$, the series for $\log(1+Y)$ and $(1+Y)^{-1}$ are Lipschitz with constants depending only on $s_*,A$. Indeed the product of $r$ such lists gains $(r!)^{1-s_*}$ by the ordered product rule, and the difference of two powers has $r$ terms. Pairing successive logarithms thus proves~\eqref{eq:three-product-bv}. The supremum plus variation of the full inverse $c/H_i$ is at most $C_{s_*}(A)(1+\mathcal D)$. For the variation of the fields, summation by parts against this inverse leaves the largest norm of a partial sum of $\sigma_i H_i'/c$. The quotient estimate bounds the part from $p_i'$ after pairing. For the other part we have exactly
\be
 \sum_{i=2}^l\sigma_i\sum_{h=1}^{i-1}\mathcal R_h'
 =\sigma_l\sum_{\substack{1\leq h<l\\ l-h\ {\rm odd}}}\mathcal R_h'.
\ee
For the last assertion use the same summation by parts on the positive orders $H_i-H_i(x_*)$, now against
\be
 \frac c{H_i(x_*)}\int_0^1(1+tY_i)^{-1}\,dt .
\ee
The integral is taken coefficient by coefficient. Its product with $(H_i-H_i(x_*))/c$ equals $\log(1+Y_i)$ and the preceding inverse estimate is uniform for $0\leq t\leq1$.
\end{proof}

\paragraph{Successive derivatives on one factor.}
We return to the original numbering of the entrances, including wall $3$. We use the weights in~\eqref{eq:three-observation-weights} and the reduction~\eqref{eq:three-recent-reduction}. The term in~\eqref{eq:three-return-symbol} illustrates why a single pair of visits does not suffice. We now sum over all the earlier entrances, separating the contribution of the angular derivative at order one.
Write $F_i=F(l_i)$, $\mathcal D_i=M_i\ehat$ and $U^{[k]}=(\ehat_I U)_{|I|=k}$ for any field $U$. Let $\pi_i F_i=C_i$. We separate from $F_i^{[k]}$, $k\geq1$, the terms in which at every transfer all the derivatives fall on a single factor, counting the spatial derivative in $\mathcal D_i$. Denote their sum by $V_i^k$. More precisely, start with $V_1^k=F_1^{[k]}$. With $B_i=e^{f_i L_i}$ the recurrence is
\bse\label{eq:three-single-factor}
\be
 d_i^k=\frac{u_i}{C_i^2}\pi_i V_i^k-\frac{u_i^{[k]}}{C_i},
\ee
\be
 V_{i+1}^k=B_i V_i^k+(B_iL_iF_i)d_i^k+M_i d_i^{k+1}+\mathcal R_i^{[k]} .
\ee
\ese
Here $M_i$ contracts the last differentiation index and $\mathcal R_i$ includes the error up to the next entrance. Thus $F_i^{[k]}-V_i^k$ collects the terms with a split of derivatives at some transfer, including those in which a derivative hits $M_i$.

\begin{proposition}[Summation of successive derivatives on one factor]\label{prop:three-single-factor}
Under the assumptions of~\autoref{prop:three-short}, for $j\geq2$, set
\bel{eq:three-angular-vector}
 W_j=\big(c_{j-1}(\ehat_l)\big)_{l=1}^3
 \sum_{\substack{i<j\\ A_i+A_j=3}}\frac{(l_i-t_0)u_i}{2C_i} .
\ee
With the norm over differentiation indices as in~\autoref{subsec:truncated-pointwise-gevrey}, one has uniformly in $j$
\bel{eq:three-single-estimate}
 \ell_j R_j\|\pi_j V_j^1+W_j\|_\infty+
 \ell_j\sum_{k\geq2}\frac{R_j^k}{(k!)^{s_*}}\|V_j^k\|_\infty=o_L(1).
\ee
\end{proposition}

\begin{proof}
\noindent{\bf 1.} \emph{The cost of increasing the number of derivatives.}
On the earlier prefix we have $\|F_i\|_\infty\lesssim(1+i)^2\ell_i^2$ by~\autoref{lem:three-quadratic} and~\autoref{prop:three-short}. At fixed $k$ the coefficient of $V_i^k$ in~\eqref{eq:three-single-factor} differs from the identity by at most $C \widetilde t_i^{-1/2+2\delta}\ell_i^4$. The bounds on these differences are summable. The coefficient of $V_i^{k+1}$ costs at most $\nu_i=C \widetilde t_i^{-1/2}\ell_i^2$, independently of $k$. Choose $s_*<\gamma<1/(2\delta)-1$. Since $1+i\lesssim \widetilde t_i^\delta$, for every $m\geq1$ we obtain
\bel{eq:three-ordered-cost}
 \sum_{i_1<\cdots<i_m} \nu_{i_1}\cdots \nu_{i_m}
 \leq\frac{1}{(m!)^\gamma}
       \bigg(\sum_i i^\gamma \nu_i\bigg)^m
 \leq\frac{C^m}{(m!)^\gamma}.
\ee
Indeed $i_\nu\geq\nu$. This summation concerns only the multipliers of the derivatives of the inverse wall coefficients. For the velocities we use the whole product~\eqref{eq:rolling-whole-transport} as in Step~{\bf 1} of~\autoref{prop:three-initial-jets}. Using a fixed radius below $\min(R_0,1)$, this gives
\be
 \|u_i^{[k]}\|_\infty\leq C^{k+1}(k!)^{s_*}\sqrt{\widetilde t_i}/L,\qquad k\geq2 .
\ee
Indeed the normal projection costs $C\sqrt{\widetilde t_i}/L$ on the initial data. At insertion the errors are rapidly decreasing even at radius one by~\eqref{eq:auxiliary-weight-cost}, and the subsequent projection costs at most $C\sqrt{\widetilde t_i}$ times a polynomial in the insertion time.

\vskip.2cm
\noindent{\bf 2.} \emph{Summing the recurrence.}
Iterate~\eqref{eq:three-single-factor} backwards from $(j,k)$. After $m$ increases the terminal factorial is at most
$((k+m+1)!)^{s_*}\leq C^{k+m+1}(k!)^{s_*}(m!)^{s_*}$.
By~\eqref{eq:three-ordered-cost}, the initial derivatives and all error insertions therefore cost at most $C^{k+1}(k!)^{s_*}$ in total. If the velocity at $i$ is differentiated again at some $h>i$, we use $\sqrt{\widetilde t_i}\, \nu_h\lesssim\ell_j^2$ for the first such factor in chronological order. We apply~\eqref{eq:three-ordered-cost} to the other $m-1$ factors. The sum over $m$ still converges since $\gamma>s_*$. Counting the choices of $i,h$ and the possible multiplier $B_iL_iF_i/C_i$, we obtain at most
\be
 C^{k+1}(k!)^{s_*}(1+j)^4\ell_j^5 .
\ee
After summation with the weights in~\eqref{eq:three-single-estimate} this costs $\Obig(\widetilde t_j^{-1/2+3\delta}\ell_j^5)=o_L(1)$.

\vskip.2cm
\noindent{\bf 3.} \emph{Direct velocity terms.}
With no increase, at $k\geq2$ the same bound times $\sqrt{\widetilde t_j}$ suffices since the weight starts at $R_j^2$. At $k=1$ the term with $B_iL_iF_i$ uses only $\|\ehat u_i\|_\infty\lesssim1$. In the term with $M_i$ the sum of the deviations from the identity after $i$ costs $C \widetilde t_i^{-1/2+3\delta}\ell_i^4$ times $\ell_i\sqrt{\widetilde t_i}/L$ at each insertion. Their total weighted cost is $o_L(1)$ by~\eqref{eq:position-count}. Projecting the remaining term gives $X(E_i u_i)/(2C_i)$ at the opposite wall for $X=\ehat_l$, up to the term with $X$ on the frame. By~\eqref{eq:three-frame-derivative} and~\eqref{eq:three-first-entrance-test}, the latter costs at most $C\ell_j R_j(1+j)^3\ell_j^3=o_L(1)$ in total. Finally we apply~\eqref{eq:three-normal-angular} with $m=j-1$ and $p=1$. The error after weighting is bounded by
\be
 o_L(1)\,\ell_j R_j \widetilde t_j^{1/2-\delta}(1+j)^2=o_L(1),
\ee
which leaves precisely $-W_j$.
\end{proof}
Thus, writing $F_j^{[k]}-V_j^k$ for the terms with derivatives on several factors, we obtain from~\eqref{eq:three-recent-reduction} and~\eqref{eq:three-single-estimate}
\bel{eq:three-mixed-reduction}
 \ell_j\|\Sigma_j\|_{j,1\leq k\leq J_j}
 =
 \ell_j\sum_{k=1}^{J_j}\frac{R_j^k}{(k!)^{s_*}}
 \big\|\pi_j(F_j^{[k]}-V_j^k)-\mathbf 1_{\{k=1\}}W_j\big\|_\infty+o_L(1),
\ee
where the subtraction is made only at $k=1$. By~\eqref{eq:three-angle-flight} and~\autoref{lem:three-common-angular}, we have
\bel{eq:three-angular-weight}
 \ell_j R_j\|W_j\|_\infty
 \lesssim\frac{1}{L(1+j)}
 \sum_{\substack{i<j\\ A_i+A_j=3}}\ell_i\sqrt{\widetilde t_i/\widetilde t_j}
 \lesssim\frac{\ell_j}{L}.
\ee
After a return from a cusp we can use the normalized position at the current entrance to improve this estimate. In fact, for $y_j=\sup_{\Mcal_{l_j}}\va_{\rm tot}^{\text{unit}}(l_j)$, we have
\bel{eq:three-angle-depth}
 \ell_j R_j\|W_j\|_\infty
 \lesssim \frac{\ell_j}{L}\min\biggl(1,\frac{1+y_j}{1+j}\biggr).
\ee
Indeed $u_i<0$, so we may enlarge the opposite-wall sum of $(l_i-t_0)|u_i|$ to both walls before using~\eqref{eq:three-opposite-telescope} with $d_*=d$. At $l_j$, causality gives $|\vb|\lesssim Y\vatot/\rho^2$, hence $|d(\va^\circ)|\lesssim\sqrt{\widetilde t_j}\,y_j$. The initial term and the sum of errors cost at most $CL+C\widetilde t_j^{1/6+\delta}\lesssim\sqrt{\widetilde t_j}$. Multiplication by $C\ell_j/L$ and by $\ell_jR_j$ gives the second bound. Since $\ell_j\lesssim\log L+j$, the angular contribution tends uniformly to zero at entrances with bounded $y_j$, however late they occur. The first bound suffices at all entrances with $\widetilde t_j\leq L^{\kappa_0}$ for fixed $\kappa_0$.

\begin{lemma}[Positive orders of the angular contribution on an alternation]\label{lem:three-angular-transport}
In the setting of~\autoref{cor:three-local-switch}, up to a first loss of a fixed bound on the positive orders of the earlier $\log|C_i|$, consider $j$ beyond the range of~\autoref{prop:three-both-start}. On a string of length $m\geq2$, with the original index $j$ and the local indices of~\autoref{prop:three-affine-product}, one has $d>0$ at $x_*$ and
\bel{eq:three-angular-uniform}
 \frac1c\max_{2\leq i\leq m}\|p_i-H_1\|_+
 +\frac1c\sum_{i<m}\|u_i\alpha_i\|=o_L(1).
\ee
The estimate is uniform for each fixed preceding bound and includes a string ending at an entrance without an observed exit.
\end{lemma}

\begin{proof}
\noindent{\bf 1.} \emph{The signed angular derivative.}
Write $D=\widetilde t_j$ and let $q$ denote the order in~\eqref{eq:three-local-order}. All lists of derivatives are evaluated at $x_*$. At the first entrance the constraint gives $d\gtrsim u_1^2/\vbtot$ by the two identities in Step~{\bf 3} of~\autoref{lem:three-speed-ratios}, with exponentially small errors. In particular $1/d$ costs at most a polynomial at order zero. For a null velocity and a tangent derivative $X$ we have
\bse
\be
 \vb\times X\vb=\tfrac12\Omega_X(\vbtot\mathbf1-\vb).
\ee
Indeed both factors on the left are orthogonal to the vector in parentheses, and the scalar product with $\mathbf1$ fixes the coefficient. Taking the third component gives
\bel{eq:three-angular-sign}
 \omega_E=-\sigma_1\Omega_E(l_1)
\ee
\ese
in the null case, since $u_1=2\vb^1$ or $\vb^2-\vb^1$. For a fixed $X=\ehat_l$, a reflection reverses the sign of $\Omega_X$. The cross product transforms by minus the inverse transpose of the reflection, whereas $\vbtot\mathbf1-\vb$ transforms by its inverse transpose.

\vskip.2cm
\noindent{\bf 2.} \emph{Transport from an earlier Kasner epoch.}
Choose a Kasner start at scale $D_*=2+t_{2k}$ with $D^{1/3}\leq D_*\lesssim D^{7/15}$, taking the first such start above $D^{1/3}$. Indeed $2+t_0\lesssim j^4\lesssim D^{4\delta}$, and~\eqref{eq:position-passage} bounds the next start by a constant times the preceding scale to the power $7/5$. This start precedes $l_1$ for large $L$. At all free times from there to the observation at $l_m$ the null and tangency identities and the reflection law can be used through order $q$ with errors smaller than any inverse power of $D$. To see this, work first with the weights $D^{-Pk}/k!$ of Step~{\bf 2} of~\autoref{aux33:cor:three-actual-string}, with $P$ large. The free constraint~\eqref{Hdom} and its first derivative have only exponentially small wall and discarded terms there. The orthogonality identity with errors follows by taking the cross product of $\vbtot\mathbf1-\vb$ with $\vb\times X\vb$ and using the two constraint defects. The divisions by $\vbtot$ and at any entrance at wall $1$ or $2$ by the corresponding $d$ have polynomial cost. Free flights are split into dyadic pieces. The errors in the angular identity and the sign changes add, since the transfer for $\Omega_X$ is scalar with multiplier $1$ or $-1$. Returning to the present weights costs at most $\exp(C(q+1)\log D)$, absorbed by $\exp(-c_1D^{1/18})$ since $q\lesssim(1+j)\log(2+j+\ell_j)$ and $\delta<1/20$ by~\eqref{eq:three-index-choices}.

\vskip.2cm
\noindent{\bf 3.} \emph{The gain at the earlier free time.}
At scale $D_*$, the first derivative of $\vb$ costs $C(1+j)$ by~\eqref{eq:velocity-free-input}. The whole product estimate in Step~{\bf 1} of~\autoref{prop:three-single-factor}, with the additional factor $\Obig(D_*^\delta)$ for conversion to components by~\eqref{eq:position-growth}, gives
\be
 \|\vb\|_+\lesssim R_j(1+j),\qquad
 \|X\vb\|_+\lesssim R_j D_*^{1/2+\delta}.
\ee
Indeed at order $k\geq2$ the cost is at most $C^{k+1}(k!)^{s_*}D_*^{1/2+\delta}$ before weighting. Since $\vbtot\gtrsim D_*^{-2/3}$, its positive orders divided by its value are $o_L(1)$. Expanding the quotient in~\eqref{eq:three-angle-flight} and using $|\vb|\lesssim\vbtot$, we obtain
\be
 \|\Omega_X\|_+\lesssim R_j D_*^{1/2+\delta}
               +R_j(1+j)^2 D_*^{2/3}.
\ee
At $l_1$, and likewise at every intervening entrance, the coefficients of the third frame vector in the fixed frame have bounded norm and positive orders $\Obig((1+j)\ell_j/\sqrt D)$. Indeed each earlier frame increment at original index $h$ costs at most $C(R_j/R_h)\ell_h/\sqrt{\widetilde t_h}$ in positive orders by Step~{\bf 1} of~\autoref{prop:three-short} and restriction. The initial coefficients cost $\Obig(R_j)$ in positive orders and the discarded errors satisfy the same summable restriction estimate. Contracting at $l_1$ and using $|\Omega_X|\lesssim1+j$ gives
\bel{eq:three-angular-cost}
 j^2\ell_j^2\|\omega_E\|_+
 \lesssim j^2\ell_j^2\big(R_j D_*^{1/2+\delta}
      +R_j(1+j)^2 D_*^{2/3}+(1+j)^2\ell_j/\sqrt D\big)+o_L(1)=o_L(1).
\ee
Here $m\leq j\lesssim D^\delta$ and $3\delta+14/45<1/2$. This proves the first bound since $c\gtrsim\ell_j^{-2}$. For the second, Step~{\bf 1} of~\autoref{prop:three-switch-test} gives $\|\alpha_i\|\lesssim(1+j)^{s_*+2}\ell_j^2$ and $\|u_i\|\lesssim_\lambda D^{-1/2}$ at the common radius. The sum tends to zero by~\eqref{eq:three-index-choices}. The comparison with the dominant transfer throughout uses only the completed passages strictly before $l_m$, as in~\autoref{aux33:cor:three-actual-string}.
\end{proof}

\subsection{The incoming product across successive alternations}
We now remove the derivatives of the incoming product, including at the prospective first loss. We return to the original numbering. At each entrance $h$ at wall $1$ or $2$ use $d_h=2(\vb^1+\vb^2)(l_h)$ and $E_h=\ve_3(l_h)$. Fix the earlier Kasner start $D_*$ of~\autoref{lem:three-angular-transport} for the observation $D=\widetilde t_j$. Use the actual fields and put
\bel{eq:three-product-history}
 \mathcal I_i=\frac12
 \sum_{\substack{D_*\leq \widetilde t_h<\widetilde t_i\\ A_h=1,2}}u_h E_h\log|C_h/d_h|,\qquad
 D_*\leq \widetilde t_i\leq D .
\ee

\begin{corollary}[Reduction to derivatives of the relative coefficients at earlier entrances]\label{cor:three-earlier-products}
In~\autoref{cor:three-local-switch} take $j$ beyond the range of~\autoref{prop:three-both-start}. Write $\overline H_i=H_i(x_*)-\mathcal I_i+\mathcal I_i(x_*)$, treating point values as constants in the lists of spatial derivatives. In the two tests one may respectively replace
\bel{eq:three-product-replacement}
 \log|H_i|\quad\text{by}\quad\log|\overline H_i|,\qquad
 H_i'/H_i\quad\text{by}\quad-\mathcal I_i'/\overline H_i .
\ee
The second replacement includes order zero. Only the values of the products at the changes of wall, and derivatives from strictly earlier entrances, are required.
\end{corollary}

\begin{proof}
We first prove two estimates at the observation radius and half that radius, respectively. Up to a first loss of a fixed bound on the positive orders of the earlier logarithms we have
\bel{eq:three-product-history-estimate}
 j\ell_j^2\max_{D_*\leq \widetilde t_i\leq D}\|H_i+\mathcal I_i\|_+=o_L(1).
\ee
For the first variation use the reference bounds and the maximum $M$ in Step~{\bf 5} of~\autoref{prop:three-switch-test} on the preceding prefix $h<j$. At half the radius and for a sufficiently large fixed $\gamma_1$ we have
\bel{eq:three-product-history-variation}
 j\ell_j^2 D^{-\gamma_1}\max_{D_*\leq \widetilde t_i\leq D}\|H_i'+\mathcal I_i'\|
 \leq C_L\varepsilon+o_L(1)M .
\ee
We vary the fields at fixed times.

\vskip.2cm
\noindent{\bf 1.} \emph{The reference fields.}
For the last transfer ending at $D_*$ we use the bound for $F$ of Step~{\bf 1} of~\autoref{prop:three-switch-test} at the intermediate radius after its entrance. Restriction to $R_j$ therefore bounds the positive orders of $ST/4$ by
\be
 C\sqrt{D_*/D}\,D_*^{2(s_*+2)\delta}\ell_j^4=o_L(j^{-1}\ell_j^{-2}).
\ee
We sum the changes of $ST/4$ before the entrance $i$. At walls $1,2$ the differentiated denominator is cancelled in~\eqref{eq:three-product-history}. Step~{\bf 3} of~\autoref{lem:three-angular-transport} bounds the sum of the positive orders of the remaining angular terms, since~\eqref{eq:three-angular-sign} holds at each of these entrances and the estimate for its positive orders in~\eqref{eq:three-angular-cost} includes the factor $j^2$. Both arguments apply at an isolated entrance as well. At wall $3$ the transfer~\eqref{eq:upper-transfer} leaves $T$ unchanged and adds $-f_h\vS_1{}^3$ to $S$, up to the discarded errors. At each scale $\widetilde t_h$ the algebraic terms at all three walls thus cost at most
\be
 C \widetilde t_h^{-1/2+2(s_*+2)\delta}\ell_h^5
\ee
by the bound on $F$ and $|f_h|$ in the same norm. This is summable from $D_*$ even after multiplication by $j\ell_j^2$. Indeed $j\lesssim D_*^{3\delta}$ and $(2s_*+8)\delta<1/2$ by~\eqref{eq:three-index-choices}. The discarded errors are summable as in Step~{\bf 2} of~\autoref{lem:three-angular-transport}.

\vskip.2cm
\noindent{\bf 2.} \emph{The varied fields.}
Separate the terms estimated directly by the data from those estimated with $M$. The former cost $C_L\varepsilon$ times a fixed power of $D$ before normalization. Indeed the varied velocity and one fixed derivative have polynomial bounds at free times by the whole product argument in Step~{\bf 4} of~\autoref{lem:three-speed-ratios}. At $D_*$ the geometric series for $\vbtot$ is bounded by $C D_*^{2/3}$. Thus the variation of $\Omega_X$ there has polynomial cost. Differentiating the sign rule for fixed $X$ preserves this estimate up to the observation. The varied errors in Step~{\bf 2} of~\autoref{lem:three-angular-transport} have at most the additional factor $C_L\varepsilon\exp(C_LD^\delta\log D)$ by the comparison in~\autoref{aux33:cor:three-actual-string}, still absorbed since $\delta<1/18$.

For the terms estimated with $M$, Step~{\bf 5} of~\autoref{prop:three-switch-test} bounds the variations of $F$, the frame and $f_h$, respectively, at the relevant half radii by
\be
 C M \widetilde t_h^{\gamma_1}\ell_h^4
 \big(\widetilde t_h^{(s_*+2)\delta},\,\widetilde t_h^{-1/2+\delta},\,\widetilde t_h^{-1/2}\big).
\ee
At the earlier free time the product thus costs at most $CM D_*^{\gamma_1+2(s_*+2)\delta}\ell_j^6$. In the angular term only the variation of the frame contributes to this estimate, with $|\Omega_X|$ and its norm bounded by $C(1+h)$ at entrance $h$ by \eqref{eq:velocity-free-input} and Step~{\bf 3} of~\autoref{lem:three-angular-transport}. Each algebraic term contains at most two factors of $F$ and one factor $f_h$. After division by $D^{\gamma_1}$, the resulting sum from $D_*$ is bounded by
\be
 CM\sum_{D_*\leq \widetilde t_h<D} \widetilde t_h^{-1/2+2(s_*+2)\delta}\ell_h^9
 =o_L(j^{-1}\ell_j^{-2})M .
\ee
Since $D_*\lesssim D^{7/15}$, increasing $\gamma_1$ absorbs the initial contribution and the fixed polynomial costs. This proves~\eqref{eq:three-product-history-variation}.

\vskip.2cm
\noindent{\bf 3.} \emph{The last change of wall.}
At earlier changes $\|1/H_i\|\lesssim\ell_j^2$ by Step~{\bf 1} of~\autoref{prop:three-switch-test}. Since $H_i-\overline H_i$ has zero constant term,~\eqref{eq:three-product-history-estimate} gives a total cost $o_L(1)$ for replacing the earlier logarithms. Their signed sum through the penultimate change is bounded in positive orders by~\eqref{eq:three-switch-identity} and the preceding bounds. Thus the proposed test controls the positive orders of $\log|\overline H_j|$ separately. Exponentiating gives $\|1/\overline H_j\|\lesssim\ell_j^2$, so the same comparison works at $j$ in the reverse direction. This proves the original test with an $o_L(1)$ error, within the strict margin of~\autoref{cor:three-local-switch}.

For the variation take $M$ over the whole prefix and use
\be
 \frac{H_i'}{H_i}+\frac{\mathcal I_i'}{\overline H_i}
 =\frac{H_i'+\mathcal I_i'}{\overline H_i}
  +\frac{H_i'}{H_i}\frac{\overline H_i-H_i}{\overline H_i}.
\ee
By Step~{\bf 5} of~\autoref{prop:three-switch-test}, $D^{-\gamma_1}\|H_i'/H_i\|\lesssim M+C_L\varepsilon$ at the changes. Thus the normalized differences cost at most $C_L\varepsilon+o_L(1)M$ by~\eqref{eq:three-product-history-estimate} and~\eqref{eq:three-product-history-variation}. We absorb $o_L(1)M$ in Step~{\bf 3} of~\autoref{cor:three-local-switch}.
\end{proof}

\begin{definition}\label{def:three-corrected-product}
In dimension $n=3$ let $S=\vS_1{}^2$ and $T=\vT^1{}_{23}$. For a spatial one-form $\varpi$ fixed in the transported coordinates, one defines the \niceword{shear--torsion product corrected at entry} by
\bel{eq:three-carried-product}
 \mathcal K[\varpi]=\frac{ST}4-\frac12\ve_3(2\vbtot+\vb^1)-\frac12\vb^1\varpi(\ve_3),
 \qquad \varpi_i=\sigma_i\,\mathrm d_x\log|C_i|\quad(A_i=1,2).
\ee
At an entrance $l_i$ to wall $A_i=1$ or $2$, one takes $C_i=C_{A_i}(l_i,\cdot)$ and $\sigma_i=1$ or $-1$, respectively. The differential $\mathrm d_x$ is taken at fixed $l_i$. One keeps $\varpi_i$ fixed until the next entrance to either of these walls, evaluating it on the moving field $\ve_3$.
\end{definition}

With $\varpi=0$ we recover $4\mathcal K[0]=(ST)^{\rreg}$, the corrected product of~\eqref{eq:corrected-product-three}. The additional term in~\eqref{eq:three-carried-product} accounts for the spatial derivative of the coefficient at the current entrance. We first use the single-wall equations without the discarded terms, with $H,V$ as in~\eqref{eq:three-physical-step}. Write $\Delta_i$ for the change from $l_i$ to any time reached in the passage and $I=I_i(v)$ for the wall integral~\eqref{eq:upper-primitive}. With all factors on the right except $I$ evaluated at entry, we obtain
\bse
\bel{eq:three-interior-correction}
 \Delta_i\mathcal K[\varpi_i]=-\frac{C_i I}{2}
 \begin{cases}
  H+\vT_3,& A_i=1,\\
  -H+VI,& A_i=2 ,
 \end{cases}
\ee
\bel{eq:three-third-correction}
 \Delta_i\mathcal K[\varpi]=
 -\frac{I}{2}\bigl(\vS_1{}^3T/2+\ve_2(2\vbtot+\vb^1)+\vb^1\varpi(\ve_2)\bigr),
 \qquad A_i=3 .
\ee
\ese
Indeed, at walls $1,2$ one has $\Delta_i(2\vbtot+\vb^1)=-C_i I$ and $\Delta_i\vb^1=\sigma_i C_i I$. The derivative term in $\Delta_i(ST/4)$ is $-C_i E_i I/2$ by~\eqref{eq:upper-transfer}. Subtraction of the differentiated velocity cancels $E_i I$ but leaves $I E_i C_i/2$. This is the derivative term in~\autoref{lem:corrected-three-variation} below after division by $4$. The last term of~\eqref{eq:three-carried-product} cancels precisely this remainder, since $E_i=\ve_3(l_i)$ stays fixed. The algebraic terms follow from~\eqref{eq:three-physical-step} with $g_i=-I$. At wall $3$ the combinations $2\vbtot+\vb^1$ and $\vb^1$ are fixed. Only $S$ and $\ve_3$ change in this expression, by $-I\vS_1{}^3$ and $I\ve_2$, respectively.

\begin{lemma}[Derivatives at the last entrance after a sequence of controlled entrances]\label{lem:three-last-extension}
Use the logarithmic thickness in~\autoref{subsec:three-quadratic}. Let $i\leq j$ and use the bootstrap bounds up to $l_j$. Suppose the positive norms $\|\log|C_h|\|_{h,+}$ are bounded by a fixed constant for $h<i$. For the varied estimates suppose also that $\|C_h'/C_h\|_{h,1/2}\lesssim_L\varepsilon\widetilde t_h^{\gamma_1}$ for $h<i$, with a fixed exponent. For a sufficiently small fixed $c_1>0$, whenever $j-i\leq c_1\log\ell_j$, one has at $l_j$, with $D=\widetilde t_j$ and some fixed $\Gamma$,
\bse
\bel{eq:three-last-jet}
 \|\ehat C_j\|_\infty+\|\ehat(ST)\|_\infty+
 \|\ehat\log|C_j|\|_\infty\lesssim D^{1/2+o(1)},\qquad
 \|\ehat\log|H_j|\|_\infty\lesssim D^{1/2+o(1)}\quad(j\in\mathcal J),
\ee
\bel{eq:three-last-var}
 \|C_j'\|_\infty+\|(ST)'\|_\infty+
 D^{-1/2}\|\ehat(ST)'\|_\infty\lesssim_L\varepsilon D^{\Gamma+o(1)} .
\ee
\ese
The bounds~\eqref{eq:three-point-list} hold through~\eqref{eq:three-check-order}, with $\gamma_2=1$ and the variation exponent enlarged if necessary. The estimates include intervening visits to wall $3$ and require no exit at $j$.
\end{lemma}
The hypotheses up to $i-1$ hold for $i-1\leq c/\xi_L$ by the proof of~\autoref{prop:three-both-start}. Indeed the positive sums of $C_h$ there are small compared with $\ell_h^{-1}$ and the weights for the variation dominate those at $R_h/2$ of order $s_*$ by~\eqref{eq:three-adaptive-scale}. The same hypotheses hold throughout~\eqref{eq:three-local-count} by the proof of~\autoref{prop:three-block-entrances}. Indeed the positive sums at~\eqref{eq:three-observation-weights} gain a factor bounded by $C/((1+h)\ell_h\omega_*\sqrt L)$ by restriction, and the estimate applies directly to $\log|C_h|$. For $C_h^{\prime}/C_h$ we use the relative variation in the same proof. This extends the two tests beyond either initial interval. A further application would require control of the positive orders of $\log|C_h|$ at $R_h$, whereas the proof recovers~\eqref{eq:three-point-list} at a smaller radius.
\begin{proof}
\noindent{\bf 1.} \emph{The first entrance after the controlled sequence.}
Write $\ell=\ell_j$. In this proof we use full norms of order $s_*$ on the current ball. At $R_i/2$, Steps~{\bf 1} and~{\bf 5} of~\autoref{prop:three-switch-test} give
\be
 \|F(l_i)\|+\frac{\|F'(l_i)\|}{C_L\varepsilon D^\Gamma}\leq\ell^{A_0},
 \qquad F=(\vS,\vT,P,P^{-1}),
\ee
for a fixed $A_0\geq1$. We omit the second term for the reference estimate. Indeed the last spatial insertion is at $i-1$, and the bound there involves only earlier coefficients. We use $1+j\lesssim\ell^{1+\beta/2}$ by~\autoref{cor:logarithmic-bounce-count}. For $i=1$ the initial radius suffices. By the whole product estimate in Step~{\bf 1} of~\autoref{prop:three-short} and the velocity variation estimate preceding~\eqref{eq:three-quotient-variation}, we can increase $\Gamma$ and $C_L$ once so that at $R_h/2$, for $i\leq h\leq j$,
\be
 \|u_h\|+\frac{\|u_h'\|}{C_L\varepsilon D^\Gamma}\lesssim\widetilde t_h^{-1/2}.
\ee

\vskip.2cm
\noindent{\bf 2.} \emph{One transfer.}
At $h=i+r$ suppose the bound of Step~{\bf 1} for $F,F'$ holds with $\ell^{A_r}$ at radius $\rho_h^*=R_h\ell^{-A_r}$. Shrinking this radius by the factor $\ell^{-A_r-2}$ makes the positive sum of $C_h$ at most $C\ell^{-2}$. The geometric series for the inverse then costs $C\ell$ since $|C_h|^{-1}\lesssim\ell$. For $h<j$ the quotient rule~\eqref{eq:three-quotient-variation} gives, with a fixed $K$,
\be
 \|f_h\|+\frac{\|f_h'\|}{C_L\varepsilon D^\Gamma}
 \lesssim \widetilde t_h^{-1/2}\ell^{K(A_r+1)} .
\ee
At half this last radius one derivative costs at most $C_{s_*}R_h^{-1}\ell^{2A_r+2}$. The factor $\sqrt{\widetilde t_h}$ in $R_h^{-1}$ cancels. All remaining factors cost powers of $\ell$. In~\eqref{eq:upper-transfer} the matrix exponential is a polynomial of bounded degree, and the spatial operator is linear in the frame coefficients. The same estimate with a larger $K$ and without $\widetilde t_h^{-1/2}$ therefore bounds the next $F$ and its normalized variation. The discarded errors are bounded at radius one by~\eqref{eq:auxiliary-weight-cost} and the varied error estimate following~\eqref{eq:three-var-energy-all}. Thus $A_{r+1}=K_0(A_r+1)$ suffices for a fixed $K_0>2$, since $R_{h+1}\leq R_h$. This reasoning also applies at wall $3$. There the changes of $S,T$ themselves contain no spatial insertion. Their contribution to $ST$ contains the factor $\widetilde t_h^{-1/2}$, also after normalized variation. No comparison of the two directions $\ve_3$ using a later exit is needed.

\vskip.2cm
\noindent{\bf 3.} \emph{The last entrance.}
Choose $c_1\log K_0<1$. Then $A_{j-i}\log\ell=o(\log D)$. At $j$ use the same bound on $1/C_j$ without applying the transfer. The resulting radius is $D^{-1/2-o(1)}$, with norms at most $D^{o(1)}$ for $F$, $1/C_j$ and their normalized variations. At a change of wall we may invert the other factor as well, since the incoming coefficient at the preceding visit remains bounded below by $c/\ell$ by the algebraic transfer and the bootstrap free bounds. More explicitly, on the intervening wall $3$ the only possible change is $-f_h\vS_1{}^3$ in $S$, bounded by $\widetilde t_h^{-1/2}$ times a power of $\ell_h$, which is $o(\ell_h^{-1})$. This proves~\eqref{eq:three-last-jet} and~\eqref{eq:three-last-var} by the product rule and restriction to half the radius. Through~\eqref{eq:three-check-order} the factorial loss $((k+1)!)^{s_*}/(k!)^s$ is $D^{o(k+1)}$. Hence we obtain~\eqref{eq:three-point-list} with $\gamma_2=1$ and any allowed $\alpha$, since $\alpha>1/2$ and $p>4$.
\end{proof}

\begin{corollary}[Spatial derivatives and first variations along an alternation]\label{cor:three-mean-extension}
Consider $M\geq3$ successive entrances alternating between walls $1$ and $2$ and ending at $j$, with the logarithmic thickness, the free bounds~\eqref{eq:three-zero-target} and the other bootstrap bounds of~\autoref{lem:three-last-extension}. Let $i$ be any entrance in this sequence. Keep the estimates of that lemma on the earlier logarithms through $i-1$, including their variations for the varied conclusion. Fix $\alpha$ as in~\autoref{prop:three-weak-transfer} and $0<\eta<\alpha-1/2$. For some sufficiently small $c_\eta>0$ the conclusions below hold throughout the range
\bse
\bel{eq:three-mean-length}
 m\log\ell_j\leq c_\eta\log D,\qquad m=j-i+1,\qquad D=\widetilde t_j .
\ee
Then at $x_*$ one has for the \emph{entire} sequence, with $X$ the first variation at fixed times and for some fixed $\Gamma$,
\bel{eq:three-mean-bound}
 \max_l |B_M(\ehat_l)|\lesssim D^{1/2+\eta},\qquad
 |B_M(X)|\lesssim_L\varepsilon D^{\Gamma+\eta}.
\ee
\ese
One also has~\eqref{eq:three-point-list} through~\eqref{eq:three-check-order} at $j$ with $\gamma_2=1$. The constants are independent of $M$ and $m$. No exit at $j$ is required.
\end{corollary}

The estimate starts, for instance, after the range of~\autoref{prop:three-block-entrances}. It does not by itself propagate the earlier bounds at $R_j$. For $\beta>2$ the dyadic count allows more than $c_\eta\log D/\log\ell_j$ successive entrances beyond that range. We return to the signed expression~\eqref{eq:three-centered-polynomial} after the proof.

\begin{proof}
\noindent{\bf 1.} \emph{The fields at the first entrance.}
Write $\ell=\ell_j$. By Step~{\bf 2} of~\autoref{lem:three-speed-sums}, $D/\widetilde t_{j-M+1}$ is at most a fixed power of $\ell$. Indeed $d$ is constant up to rapidly decreasing errors, is bounded below at the first entrance of scale $D_1=\widetilde t_{j-M+1}$ by $cD_1^{-1/2}\ell^{-7\beta/2}$ and is at most $C D^{-1/2}\ell^{\beta/2}$ at $j$. Thus the comparison in Steps~{\bf 2} and~{\bf 3} of~\autoref{aux33:cor:three-actual-string} still applies through $N+M+4$ derivatives, with $N=\lceil\ell^{2+\beta/2}\rceil$. We start the comparison with $N+2M+8$ derivatives. These orders are below the old cutoff by~\eqref{eq:position-passage} and the cost $\exp(C_L(N+2M+8)\log D)$ is absorbed by the errors at scales at least $D/\ell^C$, even with the additional variation cost $\exp(C_LD^\delta\log D)$. For the variation we take $D$ sufficiently large depending on $L$, so that $N$ also covers one order beyond~\eqref{eq:three-check-order}. On the bounded initial interval we may enlarge $C_L$ by~\eqref{eq:position-coarse-variation}.

We now restart the dominant transfer at $l_i$, numbering these last entrances $1,\ldots,m$ locally. Write $\|\cdot\|_{r,h}$ for the norm of order $s_*$ at $x_*$ with radius $r$ through order $h$. For the variation add the norm of the varied list divided by $C_L\varepsilon D^\Gamma$, choosing $\Gamma$ as in Step~{\bf 1} of~\autoref{lem:three-last-extension} and increasing it if necessary. The product rule makes this sum submultiplicative. At $R_j/2$ the same step bounds $(\vS,\vT,P,P^{-1})(l_i)$ and all $\sqrt D\,u_h$ by a fixed power of $\ell$, since $1+j\lesssim\ell^{1+\beta/2}$ and $D/D_1\leq\ell^C$. The comparison applies to both the full sequence and the last $m$ entrances. At $r_0=D^{-1/2}\ell^{-A}$, with $A$ sufficiently large, the polynomial bound in $\ell$ also holds for the inverses of $\sqrt D\,u_h$ and of $C_1$. Indeed the positive reference orders gain $2r_0/R_j$ and the point values have the lower bounds of~\eqref{eq:three-log-speed} and~\eqref{eq:rolling-coefficients}. We differentiate the inverse identity for the variation. If $m\leq2$, at most one application of Step~{\bf 2} of~\autoref{lem:three-last-extension} suffices, with a fixed power of $\ell$ lost in the radius. In Steps~{\bf 2} and~{\bf 3} we take $m\geq3$.

\vskip.2cm
\noindent{\bf 2.} \emph{The coefficients of the normalized fraction.}
At $r_0$ we claim, for a fixed $K$ independent of $m$, that
\bel{eq:three-mean-coefficients}
 \|c_k\|_{r_0,N+m-k}\leq\ell^{K(2k-1)}
 \quad(1\leq k<m),\qquad
 \bigl\|[\xi^k]\log\mathcal F\bigr\|_{r_0,N}\leq\ell^{Ck}
 \quad(2\leq k\leq m-2).
\ee
In the scaled recurrence~\eqref{eq:three-initial-series} the inverse divisor~\eqref{eq:three-scaled-divisor} costs a power of $\ell$. So do $c_0$ and all fixed coefficients, including the operator $vE$ from order $h$ to $h-1$, since its cost is at most $C\|v\|\|P\| h^{s_*}/r_0$ for $h\leq N+m$. The same estimate with the derivative on $v$ controls $Ev$, and the product rule includes the variation of the frame. In computing $c_{k+1}$, the only products with total index $k+1$ after division have both indices positive. Their exponents add to $2Kk$ and the new exponent is $K(2k+1)$. Thus $K$ absorbs the fixed powers and the number of terms, starting with $c_1$. The active margins and the speed bounds give polynomial bounds in $\ell$ for $1/c_1=g_2/v$ and $1/c_2=-g_2^2g_3/v^3$ at $x_*$. Increasing $A$ by a fixed amount after estimating these two coefficients makes their inverses bounded by powers of $\ell$ in norm as well. The formula~\eqref{eq:three-parity-normalization} and the finite logarithmic series give the second estimate, since there are at most $2^k$ ordered decompositions of $k$ into positive integers.

\vskip.2cm
\noindent{\bf 3.} \emph{One radius for the entire alternation.}
For a list of reference derivatives let $\mathcal N$ multiply each component by its order. It is a derivation by the ordered product rule. Increase the fixed exponent $A$ if needed so that the positive orders of $\log|g_2/v|,\log|g_3/v|$ are bounded at $r_0$, using $g_2/v=1/c_1$ and $g_3/v=-c_1^2/c_2$. The same restriction works for $\log|u_h/v|$ by Step~{\bf 1}. The relative variations of these factors, divided by $C_L\varepsilon D^\Gamma$, cost at most a fixed power of $\ell$ by the quotient rule. For $0\leq r\leq r_0/2$ the factor $h(r/r_0)^h$ at order $h\geq1$ is at most $2r/r_0$. As long as $\max_{2\leq h\leq m}\|\log|g_h^{\mathrm{rel}}|\|_{r,N,+}\leq1$, the exponential series gives $\|g_h^{\mathrm{rel}}\|_{r,N}\leq e|g_h^{\mathrm{rel}}(x_*)|$ for the reference fields. The active margins, the free bounds~\eqref{eq:three-zero-target} and~\eqref{eq:three-log-speed} bound these point values by a power of $\ell$. Hence $G_{\rm even}G_{\rm odd}\leq\ell^C$, since $m\leq j$. By~\eqref{eq:three-parity-centered} and~\eqref{eq:three-mean-coefficients} we obtain
\bel{eq:three-mean-dilation}
 \max_{2\leq h\leq m}\|\log|g_h^{\mathrm{rel}}|\|_{r,N,+}
 \leq\max_{2\leq h\leq m}\|\mathcal N\log|g_h^{\mathrm{rel}}|\|_{r,N}
 \leq 2\mathcal E_m(\mathcal N)\leq (r/r_0)\ell^{C m}.
\ee
The bound starts at zero and improves strictly up to $r_m=r_0\ell^{-K_1m}$ for a fixed $K_1>C$. Continuity gives it there for all $h$. For the first variation the same argument uses the unvaried $g_h^{\mathrm{rel}}$ in the two sums and~\eqref{eq:three-mean-coefficients} without the gain $r/r_0$. Thus the norms of the relative variations at $r_m$ are at most $C_L\varepsilon D^\Gamma\ell^{C m}$. We recover $C_h$ from $u_h/v$, $g_h^{\mathrm{rel}}$ and $g_{b(h)}/v$ for $h\geq2$. The comparison in Step~{\bf 1} transfers the bounds to the actual fields.

\vskip.2cm
\noindent{\bf 4.} \emph{The full mean and the last entrance.}
Enlarge $K_1$ to cover $m=1,2$ as well. For each of the last $m$ factors the positive orders of $\log|g_h|$ are bounded at $r_m$, and one derivative at $r_m/2$ through order $N-1$ costs $C/r_m$. For the preceding factors we use the given bounds at $R_j/2$ for the coefficients and Step~{\bf 1} at $r_0$ for the speeds. Their relative variations at $x_*$ cost at most $C_L\varepsilon D^\Gamma\ell^C$. Applying~\eqref{eq:three-centered-average} with the original $M$ factors therefore costs at most twice the largest bound. Choose $c_\eta$ so that $r_m^{-1}\lesssim D^{1/2+\eta}$ and the powers $\ell^{C m}$, including the free amplitude, cost at most $D^\eta$. This proves~\eqref{eq:three-mean-bound}. For $C_j^\prime$ we multiply the relative variation by $C_j$, whose norm is bounded by $e|C_j(x_*)|$ at $r_m$ after increasing $K_1$. Finally, through~\eqref{eq:three-check-order}, $((k+1)!)^{s_*}/(k!)^s\leq D^{o(k+1)}$. Using $1/2+\eta<\alpha<1$ and enlarging the variation exponent gives~\eqref{eq:three-point-list}.
\end{proof}
\par
\begin{lemma}[Cancellation in the comparison of two finite fractions]\label{lem:three-two-fractions}
Use the normalization of~\eqref{eq:three-parity-normalization}. For a second list $g_i^{\mathrm{rel},\circ}$ of invertible factors, with $g_2^{\mathrm{rel},\circ}=g_3^{\mathrm{rel},\circ}=1$, form $\mathcal F^\circ$ in the same way. Write $P_h=D_{2:h-1}$, with $P_2=1$, and likewise for $P_h^\circ$. For $\Pi_h=\prod_{i=2}^h(g_i^{\mathrm{rel}}/g_i^{\mathrm{rel},\circ})$ and $3\leq h\leq m$ one has
\bse
\bel{eq:three-cross-coefficient}
 \Pi_h^{-1}-1=(-1)^h[\xi^{h-2}]P_h P_{h+1}^\circ(\mathcal F-\mathcal F^\circ),
\ee
\bel{eq:three-cross-coefficient-back}
 \Pi_{h-1}-1=(-1)^h[\xi^{h-3}]P_h P_{h-1}^\circ(\mathcal F-\mathcal F^\circ).
\ee
\ese
These identities also hold for the truncated lists of derivatives, including first variations.
\end{lemma}

\begin{proof}
Stopping the fraction one index earlier gives
\be
 P_h\mathcal F=D_{3:h-1}+\frac{(-1)^h\xi^{h-2}}{P_{h+1}(0)}+O(\xi^{h-1})
\ee
by the determinant of two consecutive fractions. Multiply by $P_{h+1}^\circ$ and subtract the expansion of $P_{h+1}^\circ\mathcal F^\circ$ multiplied by $P_h$. In degree $h-2$ the polynomial difference $D_{3:h-1}P_{h+1}^\circ-D_{3:h}^\circ P_h$ contributes $(-1)^{h-1}$. Indeed, an interval of even length has exactly one covering by pairs alone. For odd $h$ only the first product reaches this degree, and for even $h$ only the second does. The remaining term gives $(-1)^h/\Pi_h$. This proves~\eqref{eq:three-cross-coefficient}. Interchanging the lists at $h-1$ gives~\eqref{eq:three-cross-coefficient-back}, trivially also for $h=3$.
\end{proof}

To recover~\eqref{eq:three-centered-polynomial}, vary just the first list at equality, keeping the second list fixed. Add~\eqref{eq:three-cross-coefficient-back} multiplied by $(h-1)/(h-2)$ to~\eqref{eq:three-cross-coefficient}. The left side after differentiation is the centered logarithmic derivative of the $g_i^{\mathrm{rel}}$. On the right every derivative of a polynomial is multiplied by zero. Replacing $P_h\mathcal F$ by $D_{3:h-1}$ against $X\log\mathcal F$ gives exactly the signed coefficient at $h$. We use the finite difference for the higher derivatives.

\begin{proposition}[Reduction of the radius estimate to the lowest orders of differentiation]\label{prop:three-low-orders}
Use the setting and the first two steps of the proof of~\autoref{cor:three-mean-extension}, with $m\geq3$ and without the length restriction~\eqref{eq:three-mean-length}. For the estimate~\eqref{eq:three-jet-reduction} below it suffices to have~\eqref{eq:three-mean-coefficients} and $|g_i^{\mathrm{rel}}(x_*)|\leq\ell^{C_0}$ for $2\leq i\leq m$. One needs no corresponding bound on $1/|g_i^{\mathrm{rel}}(x_*)|$. Write $\lambda_i=\log|g_i^{\mathrm{rel}}|-\log|g_i^{\mathrm{rel}}(x_*)|$, freezing the subtracted value also under variation. Count a variation as one derivative. For $1\leq J\leq N$ let $\rho_J$ be the largest radius at most $r_0$ at which $\max_{2\leq i\leq m}\|\lambda_i^{<J}\|_{\rho_J}\leq1$, where the superscript restricts the total order. Use the truncated Gevrey norm of order $s_*$ through spatial order $N$ at $x_*$. For the varied conclusion add the norm of the first variation through order $N$ multiplied at radius $r$ by $(r/r_0)/(C_L\varepsilon D^\Gamma)$, with $\Gamma$ as in Step~{\bf 1}. Then for a constant $C$ independent of $m,N,J$, one has
\bel{eq:three-jet-reduction}
 \max_{2\leq i\leq m}\|\lambda_i^{\geq J}\|_r
 \leq 4\ell^{Cm}(r/\rho_J)^J
 \qquad\text{if}\qquad \ell^{Cm}(r/\rho_J)^J\leq 1/8.
\ee
In particular for $0<\eta<\alpha-1/2$ one needs to estimate only the orders strictly below
\bel{eq:three-jet-cut}
 J=\max\bigl(1,\lceil C_\eta m\log\ell/\log D\rceil\bigr)
\ee
at radius $D^{-1/2-\eta/2}$ to obtain the conclusions~\eqref{eq:three-mean-bound} and~\eqref{eq:three-point-list}. This reduction includes an interrupted final bounce.
\end{proposition}

\begin{proof}
\noindent{\bf 1.} \emph{Comparison at the lower orders.}
The norm is submultiplicative, with products of two variations set to zero. A term of total order $k$ scales as $r^k$. Thus $\rho_J>0$ and $\rho_1=r_0$. Form $g_i^{\mathrm{rel},\circ}=g_i^{\mathrm{rel}}(x_*)\exp(\lambda_i^{<J})$ with frozen multiplier. The two lists agree below total order $J$. We multiply by the denominator of the comparison fraction before taking norms. For $3\leq h\leq m$ we have
\be
 P_{h+1}^\circ(\mathcal F-\mathcal F^\circ)
 \equiv P_{h+1}^\circ\mathcal F-D_{3:h}^\circ
 \pmod{\xi^{h-1}} .
\ee
Indeed stopping the comparison fraction at $h$ gives the quotient $D_{3:h}^\circ/P_{h+1}^\circ$ through degree $h-2$, exactly the range in~\eqref{eq:three-cross-coefficient}. At $\rho_J$ one has $\|g_i^{\mathrm{rel},\circ}\|\leq e|g_i^{\mathrm{rel}}(x_*)|$. The covering formula therefore bounds the coefficient sums of both polynomials by $\ell^{Cm}$. The coefficients of $\mathcal F$ through degree $h-2$ satisfy the same bound by~\eqref{eq:three-mean-coefficients} and~\eqref{eq:three-parity-normalization}. The difference on the right vanishes below total order $J$. Restricting to $r\leq\rho_J$ gains $(r/\rho_J)^J$ without expanding any inverse factor of the comparison list.

\vskip.2cm
\noindent{\bf 2.} \emph{Induction over the entrances.}
Suppose $\|\lambda_i\|_r\leq2$ for $2\leq i<h$. The remaining polynomial $P_h$ has coefficient sum at most $\ell^{C_1m}$ by the same covering formula. The first identity of~\autoref{lem:three-two-fractions} gives $\|\Pi_h^{-1}-1\|_r\leq\ell^{Cm}(r/\rho_J)^J$ without using $\lambda_h^{\geq J}$. The logarithmic series costs at most twice this bound. Since
\be
 \lambda_h^{\geq J}=\log\Pi_{h-1}^{-1}-\log\Pi_h^{-1},
\ee
we obtain~\eqref{eq:three-jet-reduction} and $\|\lambda_h\|_r\leq 1+1/2$. This closes the induction starting with $g_2^{\mathrm{rel}}=g_3^{\mathrm{rel}}=1$. The estimate uses the difference of adjacent logarithms only once, independently of the length.

\vskip.2cm
\noindent{\bf 3.} \emph{Choice of orders.}
If the lower orders have norm at most one at $D^{-1/2-\eta/2}$, take $r=D^{-1/2-\eta}$. For large $D$ the first radius is below $r_0$, and $C_\eta>2(C+1)/\eta$ suffices in~\eqref{eq:three-jet-cut}. A fixed bound in place of one costs only a constant reduction of the first radius, since the total orders are positive. The logarithmic count gives $J\leq N$ for large $D$. We recover the factors as in Step~{\bf 3} above. The cost $r_0/r$ for the variation is absorbed by enlarging $\Gamma$. At half the radius the operator $\mathcal N$ is bounded from the original radius since $k2^{-k}\leq1$. One spatial derivative costs $C/r$. Step~{\bf 4} above now applies without the restriction on $m$, since $1/2+\eta<\alpha$.
\end{proof}
\par

\paragraph{The signed coefficients still needed at the first entrance.}
By Step~{\bf 1} of~\autoref{cor:three-mean-extension}, the alternation meets at most $C(1+\log\ell)$ dyadic intervals. Each contains at most $C\ell^{\beta/2}$ entrances. Thus for $\beta>2$ the orders left in~\eqref{eq:three-jet-cut} are bounded by $C_\eta(1+\ell^{\beta/2-1}(1+\log\ell)^2)$. This can be much smaller than the order in~\eqref{eq:three-check-order}, but need not be bounded by a fixed integer.

We can compute the remaining derivatives in increasing order from the first entrance. Denote the part of total order $k$ by $[k]$. For $1\leq k<J$ form the comparison fraction with $\lambda_i^{<k}$ in place of $\lambda_i^{<J}$. At $x_*$ let $P_{h,*}$ denote the polynomial with the unvaried point values of the factors. Taking total order $k$ in~\eqref{eq:three-cross-coefficient} gives
\bel{eq:three-signed-low}
 \sum_{i=2}^h\lambda_i^{[k]}
 =(-1)^{h+1}[\xi^{h-2}]P_{h,*} P_{h+1,*}
 \bigl(\mathcal F-\mathcal F^\circ\bigr)^{[k]} .
\ee
Indeed the lower orders of the difference vanish. Subtracting the formula at $h-1$ gives $\lambda_h^{[k]}$ without differentiating a later factor of order $k$. All the point values follow by successive inversion of the fraction at order zero. Thus only the differences of two consecutive signed expressions in~\eqref{eq:three-signed-low} need to be estimated.

At order one, the coefficient of $[\xi^{m-2}]X\log\mathcal F$ in~\eqref{eq:three-centered-polynomial} is exactly $(-1)^m g_m^{\mathrm{rel}}\prod_{i=2}^{m-1}(g_i^{\mathrm{rel}})^2$. In particular no cancellation between the two polynomials removes this term. In the entrance variables, the part of $B_m(X)$ involving the highest derivative of the incoming $C_1$ is
\bel{eq:three-highest-incoming}
 \frac1{C_m}\prod_{i=1}^{m-1}\Bigl(-\frac{u_i}{2C_i^2}\Bigr)\,X E^{m-1}C_1 .
\ee
Here the other incoming fields are held fixed and $X$ is a spatial derivative or the variation. Indeed in~\eqref{eq:three-physical-step} only $E g_i/2$ raises the order in passing from $C_i$ to $C_{i+1}$. Its coefficient on $E C_i$ is $-u_i/(2C_i^2)$. The preceding mean in~\eqref{eq:three-centered-average} uses at most $m-1$ derivatives of $C_1$, including $X$. For the spatial derivatives the terms that stay on one factor all the way back to the initial slice are estimated in~\eqref{eq:three-single-estimate} by~\eqref{eq:three-ordered-cost}. We next include products in which the derivatives split before the first entrance.\par

\paragraph{The angular derivative in products from earlier entrances.}
A derivative falling on an inverse wall coefficient can produce many factors from the earlier evolution. We now estimate these products together, allowing arbitrarily many changes of wall, including visits to wall $3$. Only two entries in the lists of derivatives of the normal speeds will be distinguished. Both come from the same angular derivative in~\eqref{eq:three-angle-flight}.

Return to the original indices through $j$ and write $D=\widetilde t_j$, $\ell=\ell_j$. Start at the first entrance $i_0$ with $\widetilde t_{i_0}\geq L^8$, as in~\autoref{prop:three-block-entrances}. At $x_*$ freeze the components of $\ve_3(l_j)$ in the fixed frame, obtaining the field $X=\overline E_j$ of~\eqref{eq:three-observation-weights}. Complete $X$ by two constant combinations of the fixed fields with bounded coefficients and bounded inverse change of frame. We keep these three fields fixed under variation. Put $\Omega=\Omega_X(l_j,x_*)$. Let $n(i,j)$ count completed reflections between the two entrances, excluding any direct passage. At walls $1,2$ and $i_0\leq i\leq j$ we can write
\bse
\bel{eq:three-angular-inputs}
 \begin{aligned}
 &Xu_i=\mu_i\Omega+\mathcal R_{i,1},\qquad
 X^2u_i=\frac{w_{A_i}\cdot\va^\circ(l_i)}{2Y(l_i)}\,\Omega^2+\mathcal R_{i,2},\\
 &|\mathcal R_{i,1}|+\widetilde t_i^{-1/2}|\mathcal R_{i,2}|\lesssim\widetilde t_i^{-1/4}.
 \end{aligned}
\ee
Here all values are taken at $x_*$. With $p_i=\vatot\mathbf1-\va$ at $l_i$, one has
\be
 \mu_i=\frac{(-1)^{n(i,j)+1}}{2Y(l_i)}
 w_{A_i}\cdot\bigl(p_i\times(\vbtot\mathbf1-\vb)\bigr),\qquad
 |\mu_i|\lesssim\ell_i^\beta .
\ee
\ese
Indeed, the cross product formula in Step~{\bf 7} of~\autoref{prop:three-block-entrances} gives the first identity. The omitted longitudinal term costs $C(L+i\ell_i)|u_i|$ by the displacement formula. The bound for $\mu_i$ follows from $\vatot\vbtot\lesssim\ell_i^\beta$. The second identity follows by projecting~\eqref{eq:three-transverse-second} and using $2G(X\vb,X\vb)=\Omega_X^2$ up to rapidly decreasing errors. For this fixed field each completed reflection reverses the sign of $\Omega_X$ up to such errors, also at wall $3$. Summing from $i$ to $j$ and using $L\leq\widetilde t_i^{1/8}$ proves the remainder bounds.

To distinguish the indicated terms in the product rule we replace $\Omega$ in~\eqref{eq:three-angular-inputs} by an indeterminate $\omega$. All the other velocity derivatives, the velocity variations and both remainders keep their actual values. Starting with the actual lists at $i_0$, use~\eqref{eq:upper-transfer} at each completed passage with $f_i=-u_i/C_i$, including the actual errors through the next entrance. Carry the positive spatial orders of $F=(\vS,\vT,P,P^{-1})$ and all orders of $F'$, using the actual unvaried values of $F$ at each entrance. In particular every division at order zero uses the observed active coefficient. A direct passage has no principal reflection term. We apply the ordered product rule to these lists only. The parameter $\omega$ does not define a second solution. Each component of finite order is a polynomial in $\omega$ since the reciprocal series about a fixed nonzero value terminates at that order. Evaluation at $\omega=\Omega$ recovers the original derivatives.

\begin{proposition}[Contributions of the angular derivative to the lower orders in dimension $3$]\label{prop:three-angular-orders}
Use the bootstrap bounds of~\autoref{subsec:three-quadratic} with the logarithmic thickness, $\beta>2$. In a final alternation starting at or after $i_0$ as in~\autoref{prop:three-low-orders}, form the normalized logarithms $\lambda_h$ from the lists above. For $0<\eta<\alpha-1/2$ and each total order $1\leq k<J$ in~\eqref{eq:three-jet-cut}, one has, with some $c_\eta>0$,
\bel{eq:three-angular-low}
 \max_h\ \sum_{0\leq d\leq c_\eta k\log D/\log\ell}
 |\Omega|^d\,\big\|[\omega^d]\lambda_h^{[k]}\big\|_{D^{-1/2-\eta/2}}
 \leq D^{-\eta k/4}.
\ee
The constants are independent of the number of earlier entrances. One may include a first variation in the norm of~\autoref{prop:three-low-orders}, increasing the fixed exponent $\Gamma$ if necessary. The same estimate holds for the positive total orders of $\log|C_j|$ at the last entrance $j\geq i_0$, without any restriction on the earlier logarithms.
\end{proposition}

\begin{proof}
\noindent{\bf 1.} \emph{The two radii.}
Write $\nu=1+\beta/2$, so $1+i\lesssim\ell_i^\nu$ by~\autoref{cor:logarithmic-bounce-count}. Choose
\bse
\be
 A_1>(s_*+2)\nu+6,\qquad A_2>2A_1+2\beta+5,\qquad
 r_i=\frac{\ell_i^{A_1}}{(1+i)\sqrt{\widetilde t_i}} .
\ee
Use the norm of order $s_*$ at radius $r_i$ in $X$ and $r_i\ell_i^{-A_2}$ in the other two directions. For a polynomial we sum the norms of its coefficients with weights $\ell_i^{-A_2d}$ in degree $d$. Include the norm of the variation divided by $C_L\varepsilon\widetilde t_i^\Gamma$. This gives a submultiplicative norm, denoted by $\|\cdot\|_i$ in this proof, with products of two variations set to zero. Write $\|\cdot\|_{i,*}$ for the same sum omitting only the unvaried spatial order zero. Between consecutive entrances, restriction on this latter sum gains at least the factor $(\widetilde t_i/\widetilde t_{i+1})^{1/4}$ for $\Gamma\geq1$ and $L$ large. Also
\be
 \|Xf\|_{i+1}\lesssim \frac{(1+i)^{s_*}}{r_i}\|f\|_i,\qquad
 \|\ehat f\|_{i+1}\lesssim \ell_i^{A_2}\frac{(1+i)^{s_*}}{r_i}\|f\|_i .
\ee
\ese
Indeed $r_{i+1}/r_i\leq(1+i)/(2+i)$, and the factorial ratio at order $k$ costs $(k+1)^{s_*}$. The estimates hold for finite lists by starting with one additional order per completed passage. Equivalently one can use the full auxiliary norms, since the incoming data and errors have these bounds by~\eqref{eq:auxiliary-weight-cost} and the proof of~\autoref{prop:three-both-start}.

At walls $1,2$ one has $\|u_i\|_i\lesssim\widetilde t_i^{-1/2}$. Indeed after multiplication by $\sqrt{\widetilde t_i}$ the two terms involving only $X$ of orders one and two cost at most
\be
 C\bigl(\ell_i^{A_1+\beta-A_2}+\ell_i^{2A_1-2A_2}
                +\ell_i^{2A_1}\widetilde t_i^{-1/4}\bigr).
\ee
The first two orders involving another field cost at most $C\ell_i^{2A_1-A_2}$ by the bounds for $\ehat u_i$ and $\ehat^2u_i$ in Step~{\bf 1} of~\autoref{prop:three-initial-jets}.
The sum from order three onwards costs $C\widetilde t_i r_i^3$ by the whole reflection product at a fixed smaller radius. The varied speed costs less than $\widetilde t_i^{-1/2}$ in the normalized norm by Step~{\bf 4} of~\autoref{lem:three-speed-ratios} on increasing $\Gamma,C_L$. At wall $3$ the same argument gives $\sqrt{\widetilde t_i}\|u_i\|_i\lesssim\ell_i^{2A_1}$, since we left the first two orders unchanged there.

\vskip.2cm
\noindent{\bf 2.} \emph{Projection onto the three wall coefficients.}
Use the two bounds
\bse
\be
 \max_A\|C_{A,i}\|_{i,*}\leq\ell_i^{-3},\qquad
 \|(P,P^{-1})(l_i)\|_{i,*}\leq\widetilde t_i^{-\kappa},
 \qquad 0<\kappa<1/32 ,
\ee
where $C_{A,i}=C_A(l_i)$. At $i_0$ the scale is between $L^8$ and $CL^{16}$. The proof of~\autoref{prop:three-both-start} applies since $i_0\xi_L=o_L(1)$. Restriction of its weights gains at least a factor $C\ell_{i_0}^{A_1}/\sqrt L$ on the positive orders. For the variation we increase $\Gamma,C_L$ so that the initial normalized sum is at most $\widetilde t_{i_0}^{-1}$.

Suppose the bounds hold through entrance $i<j$. Only the active coefficient is inverted. Its point value and the geometric series give $\|1/C_i\|_i\lesssim\ell_i$. Thus $\|f_i\|_i\lesssim\ell_i^{1+2A_1}/\sqrt{\widetilde t_i}$, with $\ell_i$ in place of $\ell_i^{1+2A_1}$ at walls $1,2$. By~\eqref{eq:spatial-impulse-operator}, the only differentiated terms entering the three wall coefficients are $\pm\ve_3(l_i)f_i/2$ at walls $1,2$. In the norm of the coefficients in the fixed frame one has
\be
 \|\ve_3(l_i)-X\|_i\lesssim \widetilde t_i^{-\kappa}.
\ee
\ese
Indeed the unvaried values differ by at most $C\sum_{i\leq h<j}\ell_h/\sqrt{\widetilde t_h}$ by the algebraic frame equation. All other orders use the second induction bound. Hence in the projected terms the cost $\ell_i^{A_2}$ of a derivative in another direction is multiplied by $\widetilde t_i^{-\kappa}$. By Step~{\bf 1},
\bel{eq:three-angular-increment}
 \|\ve_3(l_i)f_i\|_{i+1}
 \lesssim (1+i)^{s_*+1}\ell_i^{1-A_1}\lesssim\ell_i^{-5-\nu},
 \qquad A_i=1,2 .
\ee
At all three walls the full spatial term in~\eqref{eq:upper-transfer} costs at most a fixed power of $\ell_i$. The algebraic multiplier differs from the identity by $\Obig(\ell_i^{1+2A_1}/\sqrt{\widetilde t_i})$. Iteration first gives $\|F(l_i)\|_i\lesssim\ell_i^C$. Indeed the number of increments is polynomial in $\ell_i$, the multiplier errors are summable, and replacing the unvaried values at each step costs at most a power of $\ell_i$ by~\eqref{eq:three-zero-target} and the algebraic equations for the remaining components. Thus each algebraic increment costs at most $C\ell_i^C/\sqrt{\widetilde t_i}$. This includes the passage through wall $3$ in the projected equations. All discarded increments have rapid decay at their insertion scales, also after normalized variation by the estimate following~\eqref{eq:three-var-energy-all}.

\vskip.2cm
\noindent{\bf 3.} \emph{Summation to the observation.}
For positive spatial orders we use the gain of Step~{\bf 1} also on each increment. In the shift estimate we can reserve $(\widetilde t_i/\widetilde t_{i+1})^{1/4}$ by restricting first to $r_i(1+i)/(2+i)$ with the old transverse factor and then to the new radii. For the variation the normalization gives the same gain even at order zero. The sum through any entrance $h\leq j$ in the projected equations therefore costs at most
\be
 C\sum_{i_0\leq i<h}(\widetilde t_i/\widetilde t_h)^{1/4}
      \bigl(\ell_i^{-5-\nu}+\ell_i^C/\sqrt{\widetilde t_i}\bigr).
\ee

Split at $\widetilde t_h^{1/2}$. The earlier terms gain $\widetilde t_h^{-1/8}$ and the later ones have $\ell_i\geq\ell_h/2$. Thus the sum is $\Obig(\ell_h^{-5})$. For the frame and its inverse only the algebraic terms occur, at cost $\Obig(\widetilde t_h^{-1/4}\ell_h^{C+\nu})$. The initial contributions decrease by $(\widetilde t_{i_0}/\widetilde t_h)^{1/4}$. This improves both bounds of Step~{\bf 2} for large $L$.

\vskip.2cm
\noindent{\bf 4.} \emph{Return to the pointwise radius.}
At each active entrance we can now expand $\log|C_i|$ about its point value at cost $\Obig(\ell_i^{-2})$ on the positive total orders. At walls $1,2$ Step~{\bf 1} also gives $\sqrt{\widetilde t_i}\|u_i\|_{i,*}=o(\ell_i^{-3\beta/2})$, so that~\eqref{eq:three-log-speed} permits the same expansion for $\log|u_i|$ with bounded cost. The logarithm of $|g_h^{\mathrm{rel}}|$ is a signed sum of four such logarithms. We use the actual entrances here. Comparison with the dominant transfer of~\autoref{prop:three-low-orders} is needed only after evaluation at $\Omega$, when Step~{\bf 1} of~\autoref{cor:three-mean-extension} gives rapidly decreasing errors.

In this alternation $D/\ell^C\leq\widetilde t_i\leq D$. Hence at radius $D^{-1/2-\eta/2}$ the change to the original fields and weights costs at most $(\ell^C D^{-\eta/2})^k$ at total order $k$. For the variation one power comes from the ratio to $r_0$ in~\autoref{prop:three-low-orders}. Restoring the powers of $\Omega$ up to the stated degree costs at most $D^{A_2c_\eta k}$ since $|\Omega|\leq1$. Taking $A_2 c_\eta<\eta/8$ proves~\eqref{eq:three-angular-low} for large $L$. No step uses the exit at $j$.
\end{proof}

The contribution in~\eqref{eq:three-angular-low} is summable in $k$. For the remaining terms, it would suffice by~\autoref{prop:three-low-orders} to bound, uniformly in $h$, the sum over $1\leq k<J$ of the norms at $D^{-1/2-\eta/2}$ of
\bel{eq:three-angular-tail}
 \sum_{d>c_\eta k\log D/\log\ell}\Omega^d[\omega^d]\lambda_h^{[k]} .
\ee
Here one must keep the signs before taking the norm. Each differentiation of an earlier wall integral may increase the degree in $\omega$ even at fixed final order $k$. Thus the bound on $k$ alone does not remove this last sum.\par

\paragraph{Derivatives determined by the observed entrances.}
We can dispense with part of~\eqref{eq:three-angular-tail} whatever the degree in $\omega$. The argument uses the evolution of the opposite coefficient before differentiating the inverse of the active one. We number the last $m$ entrances locally, as in~\autoref{prop:three-low-orders}, and work first with the dominant transfer. In particular $E$ denotes the field $\ve_3$ at the first of these entrances, with its spatially varying coefficients.

\begin{lemma}[Lower orders determined by the next entrances to walls $1$ and $2$]\label{lem:three-observed-orders}
In the setting of~\autoref{prop:three-low-orders}, let $\beta>2$. At $x_*$ one has for a fixed $A$ independent of $m$
\bel{eq:three-observed-orders}
 |E^b\log|g_h||\leq (\sqrt D\,\ell^A)^b,
 \qquad 2\leq h<m,\qquad 1\leq b\leq m-h .
\ee
The same bound holds for $E^b\lambda_h$. To apply~\autoref{prop:three-low-orders} it suffices to estimate~\eqref{eq:three-angular-tail} in the following directions.
\bei
\item At the last entrance one uses all the derivatives of total order $k<J$.
\item At earlier entrances one need only use sequences of the two complementary fields in a fixed basis with first field $E(x_*)$, allowing also a variation. At order one for the solution, only the direction $\ve_{A_h}(l_h,x_*)$ is needed at entrance $h$.
\eei
One takes the directions fixed under variation. The required bound is uniform in $h$ for the sum of the norms over $1\leq k<J$.
\end{lemma}

\begin{proof}
\noindent{\bf 1.} \emph{Repeated differentiation in the third direction.}
At entrance $h$ the other coefficient is $C_{h-1}$ for $h\geq2$. With $\alpha_h$ from~\eqref{eq:three-product-error}, the exact identity~\eqref{eq:three-physical-step} gives
\bel{eq:three-observed-shift}
 E\log|g_h|=\frac{2(C_{h+1}-C_{h-1})}{g_h}-\alpha_h ,
 \qquad 2\leq h<m .
\ee
No derivative occurs on the right. We use $C_i=(\sqrt D\,u_i)/(\sqrt D\,g_i)$ and $H(l_h)=H(l_1)+2V\sum_{i<h,\,A_i=2}g_i$. Thus one differentiation requires at most one more observed entrance.

For the details put $r=D^{-1/2}\ell^{-A}$ and sum $r^a|E^a f|/a!$ up to the order in use. The resulting norms of $\sqrt D\,u_i$, $\sqrt D\,g_1$, $C_1$, $H(l_1)$, $V$ and $\vT_3$ are bounded by a fixed power of $\ell$ through $m$ derivatives. Indeed, applying $E$ once to the lists at $r_0$ in Step~{\bf 1} of~\autoref{cor:three-mean-extension} costs at most $\ell^C(N+m)^{s_*}/r_0$ while reducing their length by one. Both $N$ and $m$ are bounded by powers of $\ell$, so we may take $A$ larger than the fixed exponents in this comparison.

Suppose the positive sums for $\log|g_i|$ through $\min(b-1,m-i)$ are at most one for $2\leq i\leq m$. Exponentiation and the point values bound $\sqrt D\,g_i$ and its inverse by powers of $\ell$ through these orders. For $h+b\leq m$, all indices needed in~\eqref{eq:three-observed-shift} are at most $h+1$. The sum through order $b-1$ on the right is therefore at most $\sqrt D\,\ell^C$ with $C$ independent of $b,m,A$. Integration of the derivative list, that is, multiplication at order $a$ by $r/(a+1)$, gives at most $r\sqrt D\,\ell^C<1$ for the positive sum through order $b$. This proves the induction. We absorb $b!\leq m^b$ by increasing $A$. Subtracting the logarithm with index $2$ or $3$ proves the assertion for $\lambda_h$.

\vskip.2cm
\noindent{\bf 2.} \emph{Mixed derivatives and the first variation.}
Freeze the coefficients of $E$ at $x_*$ to obtain a field $X_0$ and complete it by two constant combinations of the fixed fields with uniformly bounded change of basis and inverse. We use the radius $r=D^{-1/2-\eta/2}$ and the variation weight of~\autoref{prop:three-low-orders}. Assume the indicated sums of the remaining terms are bounded in these directions. By~\eqref{eq:three-angular-low} the corresponding sums for the full logarithms are bounded. After evaluation at $\Omega$ the comparison in Step~{\bf 1} of~\autoref{cor:three-mean-extension} applies. A fixed reduction of $r$ makes the given positive sums less than $1/4$. We take the maximum over sequences of fields at each order, which preserves the product inequality and costs only another fixed reduction of radius on returning to the original norm.

Suppose that the sums through total order $k-1$ are at most one for all $\lambda_i$. By~\eqref{eq:three-observed-shift} and the bounds on $g_2,g_3$ at $r_0$, the sums through that order for $E\lambda_h$, $4\leq h<m$, cost at most $\sqrt D\,\ell^C$. This includes the variation of $E$. Hence a derivative of total order $k$ with innermost spatial field $X_0$ costs at most $D^{-\eta/2}\ell^C$ after weighting. Indeed the shift costs a factor at most $r$, and the coefficients of $E-X_0$ have zero unvaried value. Their positive sums, including the varied value, are bounded by $\ell^C r/r_0$ by restriction from $r_0$. Multiplying by the derivative of $\lambda_h$ therefore uses only the orders through $k-1$ of this logarithm. Moving any occurrence of $X_0$ to the right costs at most $k$ commutators. Each bracket of fixed fields has fixed Gevrey coefficients and reduces the order by one. The total additional cost is at most $kr\ell^C$ by the product rule. Since $J$ is bounded by a power of $\ell$, the sum of all these bounds for $k<J$ tends to zero. This closes the induction, with $\lambda_2=\lambda_3=0$.

At first order~\eqref{eq:three-completed-direction} also bounds the derivatives along $\ve_2$ at wall $1$ and $\ve_1$ at wall $2$, by~\eqref{eq:spatial-impulse-operator}. The speed and the factor of index $2$ or $3$ in $\lambda_h$ have the same type of bound by the speed estimates and the bounds at $r_0$. Thus only the stated first direction remains at each earlier entrance. We never apply this argument at $m$.
\end{proof}
\par

\paragraph{The third direction at the last entrance.}
We reduce the derivatives containing $E$ at $m$ to a single coefficient computed at the first entrance. In~\eqref{eq:three-initial-series} let $\mathscr R_i$ be the left side minus the right side, before truncation, for the finite fraction~\eqref{eq:three-fraction}. With $D_m$ as in~\autoref{prop:three-impulse-cancellation}, one has the exact identity
\bse
\bel{eq:three-terminal-residual}
 D_m(\zeta)^2\mathscr R_1
 =(-\zeta)^{m-1}\bigl(Eg_m+2C_{m-1}+\alpha_m g_m+
                  \mathbf1_{\{A_m=1\}}\zeta V\bigr).
\ee
Indeed the two substitutions in Step~{\bf 1} of that proof give $\mathscr R_i=-\zeta\mathscr R_{i+1}/\Psi_{i+1}^2$. The recurrence for $D_m$ gives $\prod_{i=2}^m\Psi_i=D_m$. Substitution of $\Psi_m=g_m$ proves the formula for either last wall. In particular,
\bel{eq:three-terminal-scalar}
 Eg_m=(-1)^{m-1}D_m(0)^2[\zeta^{m-1}]\mathscr R_1
                -2C_{m-1}-\alpha_m g_m .
\ee
\ese
Only the coefficients of $\Psi_1$ through degree $m-1$ have to be differentiated. These follow from the first entrance by~\eqref{eq:three-initial-series}. The coefficient of degree $m$ occurs without an $E$ derivative and with multiplier $-(2u_1+md)$. We obtain it by expanding the \emph{finite} fraction, recovering its factors from the preceding coefficients by successive inversion. Thus we never divide by $2u_1+md$, which may vanish.

More precisely, set $r=D^{-1/2-\eta/2}$ and freeze $D_{m,*}(0)=\prod_{i=2}^m g_i(x_*)$ also under variation. For $J\geq2$ the only additional estimate needed after the tests in the two complementary directions, now also at $m$, is
\bel{eq:three-terminal-test}
 |D_{m,*}(0)|^2\,\big\|\bigl([\zeta^{m-1}]\mathscr R_1\bigr)^{<J-1}\big\|_r
 \lesssim D^{\eta/2}\ell^{C_0}
\ee
for some fixed $C_0$. Here the norm includes the point value. In particular for $J=2$ only one scalar value is needed in addition to the transverse derivatives and the variation.

To see sufficiency, repeat Step~{\bf 2} of~\autoref{lem:three-observed-orders} at $r\ell^{-P}$ for a sufficiently large fixed $P$. Maintain a bound $(1+m)^{-1}$ for the positive sums of the logarithms. This is possible for the prescribed directions by restriction since $m$ is bounded by a power of $\ell$. Through total order $k-1$ the squared quotient $D_m(0)^2/D_{m,*}(0)^2$ now has bounded norm by exponentiation of twice the sum of the $m-1$ logarithmic increments. The two factors of indices $2,3$ used in the normalization have positive sums $\Obig(\ell^C r/r_0)$ before the additional restriction. Dividing~\eqref{eq:three-terminal-scalar} by $g_m$ and applying the derivative weight therefore costs at most
\be
 C r\ell^{-P}\sqrt D\,\ell^C(1+D^{\eta/2}\ell^{C_0})
\ee
at order $k$. Taking $P$ large absorbs $J(1+m)$ as well. This closes the lower-order induction under~\eqref{eq:three-terminal-test}, and $\ell^{-P}$ is absorbed by the strict choice of $C_\eta$ in~\eqref{eq:three-jet-cut}. The identity alone does not bound the signed coefficient in~\eqref{eq:three-terminal-test} uniformly in $m$.\par

\subsection{Signed sums in terms of derivatives at the first entrance}
\label{subsec:three-first-moments}

The residual in~\eqref{eq:three-terminal-test} concerns the end of the observed sequence. Stopping the same calculation one entrance earlier gives the next active coefficient. We use this fact to compute both transverse derivatives and the last residual from the same list at the first entrance. We then bound part of each expression uniformly in the length of the alternation. In particular we need not estimate derivatives of an inverse matrix at successive entrances.

We work in the setting of~\autoref{prop:three-low-orders} with $J\geq2$. A star indicates evaluation at $x_*$ without variation. Freeze the scale $v_*=2u_m(x_*)$, obtained from $2u_1+(m-1)d$, and put $G_i=g_i/v_*$. Denote by $P_h$ here and in the next two subsections the polynomial $D_h(-v_*^2 z)/v_*^{h-1}$, so that
\bse
\bel{eq:three-moment-scale}
 P_1=1,\quad P_2=G_2,\quad P_h=G_hP_{h-1}-zP_{h-2}\quad(h\geq3),\qquad
 P_h(0)=\prod_{i=2}^hG_i .
\ee
The moments we use are the coefficients
\bel{eq:three-moment-data}
 \mathfrak m_j=(-1)^j v_*^{2j+1}\Psi_{1,j+1},\qquad 0\leq j\leq m-2 .
\ee
\ese
They are determined at the first entrance by~\eqref{eq:three-initial-series}. Write $h=2p_h+1+\epsilon_h$ with $\epsilon_h\in\{0,1\}$ for $1\leq h\leq m$. For $h<m$ form the Hankel determinants
\bel{eq:three-moment-minors}
 \Delta_h=\det(\mathfrak m_{a+b+\epsilon_h})_{0\leq a,b\leq p_h},
 \qquad \Delta_{-1}=\Delta_0=1,\qquad
 \widehat\Delta_h=\Delta_h/\Delta_{h,*}.
\ee
At $h=m$ we lack the last moment. Write $\mathscr R_1^{<m}$ for the residual obtained by substituting the polynomial $\sum_{k<m}\Psi_{1,k}\zeta^k$ in~\eqref{eq:three-initial-series}. In the matrix for $h=m$ multiply the last row except its last entry by $\kappa_m$ and put $\nu_m$ in that entry, where
\bse
\bel{eq:three-moment-border}
 \kappa_m=(2u_1+md)/v_*,\qquad
 \nu_m=(-1)^{m-1}v_*^{2m-2}[\zeta^{m-1}]\mathscr R_1^{<m}.
\ee
Denote the determinant so obtained by $\Delta_m^\dagger$ and set
\bel{eq:three-moment-residual}
 \mathcal T_m=P_{m,*}(0)^2\Delta_m^\dagger/\Delta_{m-2,*}.
\ee
\ese
No division by $\kappa_m$ occurs, even under variation. All the normalizations use only point values.

\begin{lemma}[Recovery of the wall coefficients and the residual at the last entrance]\label{lem:three-moment-readout}
For the dominant transfer one has
\bse
\bel{eq:three-moment-product}
 \Delta_h=\prod_{i=2}^{h+1}G_i^{-(h+2-i)},\qquad
 \frac{g_{h+1}}{g_{h+1,*}}=
 \frac{\widehat\Delta_{h-1}^2}{\widehat\Delta_{h-2}\widehat\Delta_h}
 \quad(1\leq h<m),
\ee
\bel{eq:three-moment-exact}
 \mathcal T_m=(-1)^{m-1}\widehat\Delta_{m-2}\,
 D_{m,*}(0)^2[\zeta^{m-1}]\mathscr R_1 .
\ee
\ese
These identities hold for the lists of derivatives, including the first variation. At order zero the absolute value of~\eqref{eq:three-moment-exact} is exactly the scalar to be estimated in~\eqref{eq:three-terminal-test}.
\end{lemma}

\begin{proof}
\noindent{\bf 1.} \emph{Stopping at $h$.} Write $\mathfrak m_j^{(h)}$ for the moments of the fraction stopped at $g_h$. For $h\geq2$ their generating function is $v_*/\Psi_2^{(h)}(-v_*^2z)$, where the superscript means that the fraction ends at $g_h$. This follows from~\eqref{eq:three-fraction}. For $h=1$ the generating function is zero. The first difference is
\be
 \mathfrak m_j-\mathfrak m_j^{(h)}=0\quad(j<h-1),\qquad
 \mathfrak m_{h-1}-\mathfrak m_{h-1}^{(h)}=\frac{1}{P_h(0)^2G_{h+1}}\quad(h<m).
\ee
Indeed each earlier substitution $Y\mapsto (G_i-zY)^{-1}$ delays the first difference by one degree and divides it by $G_i^2$.

For the stopped fraction the determinant of size $p_h+1$ vanishes. Multiplication of the generating function by $P_h$ gives a polynomial of degree less than $p_h+\epsilon_h$ by~\eqref{eq:three-moment-scale}. Hence the coefficient vector of $z^{p_h}P_h(1/z)$, in ascending powers, lies in the kernel of this matrix. Only its last diagonal entry changes on restoring the next level. Its cofactor is $\Delta_{h-2}$, so $\Delta_h=\Delta_{h-2}/(P_h(0)^2G_{h+1})$. This gives both identities in~\eqref{eq:three-moment-product} by induction.

\vskip.2cm
\noindent{\bf 2.} \emph{Stopping at $m$.} The same vanishing determinant with its last row multiplied by $\kappa_m$ gives
\be
 \Delta_m^\dagger=\Delta_{m-2}\bigl(\nu_m-\kappa_m\mathfrak m_{m-1}^{(m)}\bigr).
\ee
In the residual, restoring the coefficient of $\zeta^m$ of the finite fraction changes degree $m-1$ by $-(2u_1+md)\Psi_{1,m}$. Indeed the finite fraction gives $\mathfrak m_{m-1}^{(m)}=(-1)^{m-1}v_*^{2m-1}\Psi_{1,m}$. Hence
\be
 \nu_m-\kappa_m\mathfrak m_{m-1}^{(m)}
 =(-1)^{m-1}v_*^{2m-2}[\zeta^{m-1}]\mathscr R_1.
\ee
Since $v_*^{m-1}P_{m,*}(0)=D_{m,*}(0)$, this proves~\eqref{eq:three-moment-exact}. The argument uses polynomial identities after clearing the invertible entrance factors.
\end{proof}

\paragraph{Uniform summation by moment index.}
For each $h\leq m$ use the frozen polynomials
\bel{eq:three-frozen-basis}
 Q_i(z)=z^iP_{2i+1+\epsilon_h,*}(1/z),\qquad 0\leq i\leq p_h .
\ee
In the moment matrix take $Q_i$ in place of $z^i$ on the rows and columns. Thus the entry $(i,l)$ is the sum of $[z^j](z^{\epsilon_h}Q_iQ_l)\,\mathfrak m_j$ over $j$. Multiply row $i$ by $G_{2i+2+\epsilon_h,*}$, except for the last row when $h=m$. In this last row use $\kappa_m\mathfrak m_j$ in place of $\mathfrak m_j$ for $j<m-1$ and $\nu_m$ for $j=m-1$. Only the last diagonal entry uses $\nu_m$.

Expand each ordinary row as its value at $x_*$ plus its positive total orders. Always expand the last row for $h=m$ in full. In a term of the determinant let $w$ be the sum of $j+1$ over the moments chosen in the positive parts and in this last row, counting $\nu_m$ with weight $m$. Rows kept at their frozen values cost zero.

\begin{proposition}[Uniform estimate for the terms of small total moment index]\label{prop:three-moment-small}
These determinants are $\widehat\Delta_h$ for $h<m$ and $\mathcal T_m$ for $h=m$. In the setting of~\autoref{prop:three-low-orders}, put $r=D^{-1/2-\eta/2}$ and $\chi_h=\mathbf1_{\{h=m\}}$. For some $c_\eta>0$ independent of $m$, the sum of the norms at $r$ of the terms of total order $k$ with
\bel{eq:three-moment-limit}
 w\leq c_\eta(k+\chi_h)\log D/\log\ell
\ee
is at most $D^{\eta\chi_h/8-\eta k/4}$, for $1-\chi_h\leq k<J-\chi_h$. One may include the first variation. The last bounce need not be complete.
\end{proposition}

\begin{proof}
\noindent{\bf 1.} \emph{The frozen rows.}
For $s=2i+1+\epsilon_h$ the kernel identity in~\autoref{lem:three-moment-readout} shows that $Q_i$ pairs to zero at $x_*$ with every polynomial of degree less than $i$. Indeed all indices in these pairings are less than $s-1$. For $s<m$ the pairing with itself is
\be
 P_{s,*}(0)^2\bigl(\mathfrak m_{s-1,*}-\mathfrak m_{s-1,*}^{(s)}\bigr)=1/G_{s+1,*}.
\ee
Thus the ordinary rows at $x_*$ are the rows of the identity. The triangular changes of basis and row factors divide the determinant by $\Delta_{h,*}$ for $h<m$. For $h=m$ the leading block contributes the factor $1/\Delta_{m-2,*}$, and the two last leading coefficients give $P_{m,*}(0)^2$. In fact, in changing the last row one adds multiples of the preceding rows multiplied by $\kappa_m$, so this computation holds even when $\kappa_m$ vanishes.

\vskip.2cm
\noindent{\bf 2.} \emph{Cost of one moment.}
At $r_0=D^{-1/2}\ell^{-A}$, Steps~{\bf 1} and~{\bf 2} of~\autoref{cor:three-mean-extension} give
\be
 \|\mathfrak m_j\|_{r_0,N+1}\leq\ell^{C(j+1)},\qquad
 \|\kappa_m\|_{r_0,N}+\max_{2\leq i\leq m}(|G_{i,*}|+|G_{i,*}|^{-1})\leq\ell^C,\qquad
 \|\nu_m\|_{r_0,N}\leq\ell^{Cm}.
\ee
Indeed $\mathfrak m_j=(-1)^j(v_*/v)^{2j+1}c_{j+1}$ with $v=2u_m$. For both $G_{i,*}$ and its inverse we use the free bounds~\eqref{eq:three-zero-target}, the active margins and~\eqref{eq:three-log-speed}. The upper bound for the relative factors alone would not suffice. For the last estimate use the recurrence one more time with the coefficient of degree $m$ set to zero, without dividing by the next speed. The differentiation $v_*E$ costs at most $C|v_*|\ell^C(N+1)^{s_*}/r_0\leq\ell^{C'}$, also when the frame varies. The quadratic products have total index at most $m$.

By~\eqref{eq:three-moment-scale}, $[z^a]Q_i$ is a signed sum of products of $2a+\epsilon_h$ frozen factors. Choosing their positions determines the remaining adjacent pairs, so there are at most $m^{2a+\epsilon_h}$ products. As $j=a+b+\epsilon_h$ in an entry, the moment with both polynomial coefficients and the row factor costs at most $\ell^{C(j+1)}$.

\vskip.2cm
\noindent{\bf 3.} \emph{Summation.}
At order $k$ at most $k+\chi_h$ rows have to be expanded. All other rows fix their columns. Since $m,J$ are bounded by powers of $\ell$, choosing the rows, permuting their columns, choosing the powers in each entry and distributing the orders costs at most $\ell^{C(k+\chi_h)}$. The product inequality includes the ordered Leibniz rule. With $w\leq W$ the total cost at $r$ is therefore at most
\be
 \ell^{C(W+k+\chi_h)}(r/r_0)^k
 =\ell^{C(W+k+\chi_h)+Ak}D^{-\eta k/2}.
\ee
Take $W$ equal to the right side of~\eqref{eq:three-moment-limit}, with $Cc_\eta<\eta/16$, and then take $D$ large. The remaining powers of $\ell$ cost at most $D^{\eta(k+\chi_h)/16}$, giving a bound $D^{\eta\chi_h/8-3\eta k/8}$. This also covers $k=0$ at the last entrance.
\end{proof}

\paragraph{The sums left at the lowest orders.}
The same polynomial occurs in both estimates. Put $W_h(z)=z^{h-1}P_{h,*}(1/z)^2=z^{\epsilon_h}Q_{p_h}(z)^2$. For the terminal value and for a fixed transverse derivative or variation $X$ at the earlier entrances, respectively, one has
\bse
\bel{eq:three-moment-scalar}
 \mathcal T_{m,*}=P_{m,*}(0)^2\nu_{m,*}
       +\kappa_{m,*}\sum_{j=0}^{m-2}([z^j]W_m)\,\mathfrak m_{j,*},
\ee
\bel{eq:three-moment-transverse}
 X\log|\Delta_h/\Delta_{h-2}|(x_*)=
 G_{h+1,*}\sum_{j=0}^{h-1}([z^j]W_h)\,X\mathfrak m_j(x_*),\qquad 1\leq h<m .
\ee
\ese
Indeed the ordinary rows are frozen identity rows in the first calculation. In the second, differentiating the determinant at the identity gives the trace, and the leading block of size $p_h$ cancels on subtracting the trace for $h-2$. In particular, if $Z_h=\sum_{i=2}^h X\log|g_i|(x_*)$, the left side is $-Z_h-Z_{h+1}$ by~\eqref{eq:three-moment-product}. Thus one recovers each derivative by alternating addition and subtraction, starting from $Z_1=0$.

For clarity we give a sufficient estimate for the terms outside~\eqref{eq:three-moment-limit}. Let $U_{h,k}$ be their \emph{signed sum} at order $k$. For $h<m$ restrict to sequences of the two complementary fields in~\autoref{lem:three-observed-orders}, including the variation. At $h=m$ use all fields. It suffices to prove, with $C_0$ fixed,
\bel{eq:three-moment-remaining}
 \max_{h<m}\sum_{1\leq k<J}\|U_{h,k}\|_r\lesssim\ell^{C_0},\qquad
 \sum_{0\leq k<J-1}\|U_{m,k}\|_r\lesssim D^{\eta/2}\ell^{C_0}.
\ee
Indeed, by~\autoref{prop:three-moment-small} the same bounds then hold for the full positive orders of $\widehat\Delta_h$ and for $\mathcal T_m$ through the indicated orders. At $r\ell^{-P}$, with $P$ large, the logarithmic series about $\widehat\Delta_{h,*}=1$ and~\eqref{eq:three-moment-product} bound the positive sums for $\log|g_i|$ in the complementary directions by $(1+m)^{-2}/4$. This includes $g_m$ by the three determinants of indices $m-1,m-2,m-3$. We now maintain the bound $(1+m)^{-2}$ in all directions by induction as in Step~{\bf 2} of~\autoref{lem:three-observed-orders}. At order $k$ we need $\widehat\Delta_{m-2}^{-1}$ only through order $k-1$. Its norm is bounded by an absolute constant, since the exponents in~\eqref{eq:three-moment-product} sum to at most $m^2$. Thus~\eqref{eq:three-moment-exact} gives the required bound in~\eqref{eq:three-terminal-test} at the reduced radius through order $k-1$. Increasing $P$ absorbs $J(1+m)^2$ in the estimate following that test. The strict choice in~\eqref{eq:three-jet-cut} still permits this reduction.

Already for $J=2$ the large indices in~\eqref{eq:three-moment-scalar} and~\eqref{eq:three-moment-transverse} can cost $\ell^{Cm}$ if we apply~\eqref{eq:three-mean-coefficients} separately.

\paragraph{Cancellation of the algebraic terms at every moment index.}
There is a further cancellation in~\eqref{eq:three-terminal-test} even above~\eqref{eq:three-moment-limit}. It is important here to use the whole residual before taking the coefficient. Put
\bel{eq:three-pairing-series}
 \mathcal Y(z)=\Psi_1(-v_*^2 z)/v_*,\qquad
 \mathcal L_h(B)=[z^{h-1}]P_h(z)^2B(z),\qquad 1\leq h\leq m .
\ee
Here we differentiate the factors in $P_h$. Only the change of basis in~\eqref{eq:three-frozen-basis} uses their frozen values.

\begin{lemma}[Uniform estimate for the terms without spatial differentiation of the fraction]\label{lem:three-terminal-algebraic}
At $x_*$ one has
\bel{eq:three-terminal-derivative}
 \big|(-1)^{m-1}D_m(0)^2[\zeta^{m-1}]\mathscr R_1
           -\mathcal L_m(v_* E \mathcal Y)\big|\leq\ell^C .
\ee
The same estimate holds in the truncated norm up to total order $k$ if the positive sums up to that order for $\log|g_i|$ are at most one at a radius no greater than $r_0$, including the first variation. At order zero no derivative bound on the $g_i$ is required.
\end{lemma}
\phantomsection\label{rates:use:26253}

\begin{proof}
Write $N_h$ for the numerator of the fraction $\mathcal Y$ stopped at $h$, with denominator $P_h$. It obeys~\eqref{eq:three-moment-scale} with $N_0=1$, $N_1=G_1$ and the recurrence starting at $h=2$. For $a\geq0$ one has
\bel{eq:three-terminal-polynomial}
 \mathcal L_h\bigl(z^a(1,\mathcal Y,\mathcal Y^2,z\partial_z \mathcal Y)\bigr)
 =[z^{h-1-a}]\bigl(P_h^2,P_h N_h,N_h^2,
                    z(P_h\partial_z N_h-N_h\partial_z P_h)\bigr).
\ee
Indeed $\mathcal Y-N_h/P_h=O(z^h)$. For $h=m$ the equality of fractions is exact, so $a=-1$ is allowed too. In the first three products a term of degree $h-1-a$ contains respectively $2a$, $2a+1$, $2a+2$ single factors, the remaining positions being paired. The last product uses $2a+1$ single factors and a multiplier of modulus at most $2h$. A negative count gives zero. Since each $G_i$ costs at most a power of $\ell$ by exponentiation, the norm of the entire right side is bounded by $\ell^{C(1+\max(a,0))}$.

By~\eqref{eq:three-initial-series}, $\mathscr R_1(-v_*^2z)-v_* E \mathcal Y$ is a linear combination of the entries on the left before projection with $-1\leq a\leq1$. In particular the spectral derivative contributes $(d/v_*-v_*z\vT_3)\partial_z \mathcal Y$, and the quadratic term contributes $2C_1\mathcal Y(\mathcal Y-G_1)/z$. All multipliers cost powers of $\ell$ by the first entrance bounds. The residual vanishes below degree $m-1$ by~\eqref{eq:three-terminal-residual}. Applying $\mathcal L_m$ proves~\eqref{eq:three-terminal-derivative}.
\end{proof}

Thus at order zero the only sum still needed for~\eqref{eq:three-terminal-test} is
\bel{eq:three-terminal-pure}
 \mathcal L_m(v_* E \mathcal Y)
 =\mathbf1_{\{m\ {\rm odd}\}}Eg_1-v_*\sum_{j=0}^{m-2}\bigl([z^{m-2-j}]P_m^2\bigr)E\mathfrak m_j .
\ee
The algebraic cancellation alone gives no estimate for this derivative. In fact Step~{\bf 2} of~\autoref{prop:three-impulse-cancellation} identifies $\mathcal L_h(v_*X \mathcal Y)$ with the sum of $Xg_i$ over $i\leq h$ of the parity of $h$. For $h=m-2$ and $X=E$ this is bounded by $\ell^C$ by~\eqref{eq:three-observed-shift}, using the first entrance bounds for $i=1$. For $h=m$ the extra term is precisely $Eg_m$. Bounding it by a future value of the opposite coefficient would exclude an interrupted last passage.

\paragraph{Using the evolution before the first entrance.}
We now estimate a further part of~\eqref{eq:three-moment-remaining}, including large indices. We distinguish derivatives of the incoming fields from factors of their angular derivative. The distinction is relevant even at order zero in~\eqref{eq:three-terminal-pure}, since computing $E\mathfrak m_j$ at the first entrance already requires spatial derivatives up to order $j+2$.

Let $i\geq i_0$ be the original index of the first of the $m$ entrances and put $D_{\rm in}=\widetilde t_i$. Use the construction of~\autoref{prop:three-angular-orders} ending at $i$, with $X=\overline E_i$ fixed. In the incoming lists for $F=(\vS,\vT,P,P^{-1})$ keep the parameter $\omega$ of~\eqref{eq:three-angular-inputs}. At $i$ we apply the same substitution to $X\vb,X^2\vb$ componentwise, before forming $u_1,d$. This is legitimate since the cross product and~\eqref{eq:three-transverse-second} give the two decompositions before projection, with at most powers of $\ell_i$ in the remainders by the logarithmic position bound. As before all varied velocities keep their actual values.

In computing the moments from the first entrance we multiply each input of spatial order $b$ by $\tau^b$, also for varied fields. This counts all spatial differentiations on the incoming lists, including those on the frame. The variation itself does not add a power of $\tau$. In the determinant expansion we first freeze every ordinary row of order zero at its actual value. We introduce the two parameters only in the positive parts of the ordinary rows and in the full terminal row. We distribute the ordered derivatives before counting powers of $\tau$. No commutation of derivatives on the formal lists is needed. The frozen point factors in~\eqref{eq:three-frozen-basis} are unchanged. Evaluate at $\tau=1,\ \omega=\Omega_X(l_i,x_*)$ after collecting coefficients. Both parameters are formal and no intermediate list has to come from a second development.

\begin{proposition}[Derivatives at the first entrance and powers of the angular derivative]\label{prop:three-moment-history}
Under the assumptions of~\autoref{prop:three-angular-orders}, in the determinant expansion of~\autoref{prop:three-moment-small}, use $1\leq k<J$ for ordinary determinants and $0\leq k<J-1$ for the terminal determinant. Fix the weight $w\geq1$ at such an order $k$. One considers the contributions of $\tau^b\omega^q$ for which
\bel{eq:three-moment-history}
 b-q\geq M(w+k)\frac{\log\ell}{\log D}.
\ee
For $M$ sufficiently large the sum of their norms at $r$ is bounded by $\ell^{-2w}D^{-\eta k/4}$, uniformly in $m$. This includes the first variation. At $k=0$ the same conclusion applies to each summand with $E\mathfrak m_j$ in~\eqref{eq:three-terminal-pure}, with $w=j+2$.
\end{proposition}

\begin{proof}
\noindent{\bf 1.} \emph{Earlier entrances.}
Fix $0<\kappa<1/48$ and $0<\lambda<\min(\kappa/4,\eta/16)$. For $i_0\leq\iota\leq i$ use the radii of Step~{\bf 1} of~\autoref{prop:three-angular-orders} with the following changes. Writing $\varrho_\iota=\ell_\iota^{A_1}/((1+\iota)\sqrt{\widetilde t_\iota})$, we use the following radius in $X$, radius in each transverse direction and weight per power of $\omega$, respectively
\bel{eq:three-moment-radii}
 \varrho_\iota\widetilde t_\iota^\lambda,\qquad
 \varrho_\iota\ell_\iota^{-A_2}\widetilde t_\iota^{-\lambda},\qquad
 \ell_\iota^{-A_2}\widetilde t_\iota^{-\lambda}.
\ee
The weight for the variation is unchanged. The restriction between entrances still gives the factor $(\widetilde t_\iota/\widetilde t_{\iota+1})^{1/4}$ since $1/2-\lambda>1/4$ and the index factor $(1+\iota)/(2+\iota)$ remains available for a derivative. The initial comparison now costs at most $CL^{-1/2+16\lambda}\ell_{i_0}^{A_1}$ on positive spatial orders. This is $o_L(\min(\ell_{i_0}^{-3},\widetilde t_{i_0}^{-\kappa}))$.

At walls $1,2$ each added power of $\widetilde t_\iota^\lambda$ in the first two terms involving only $X$ is cancelled by the weight of $\omega$. Mixed second derivatives gain the transverse factor. After multiplication by $\sqrt{\widetilde t_\iota}$, the remainders and orders at least three cost at most
\be
 C\ell_\iota^C\bigl(\widetilde t_\iota^{-1/4+2\lambda}+\widetilde t_\iota^{-1/2+3\lambda}\bigr).
\ee
At wall $3$ the speed costs at most $\widetilde t_\iota^{-1/2+2\lambda}\ell_\iota^C$. Thus the full spatial term in the transfer costs at most $\widetilde t_\iota^{3\lambda}\ell_\iota^C$ and the frame increment at most $\widetilde t_\iota^{-1/2+2\lambda}\ell_\iota^C$. Iteration gives $\|F(l_\iota)\|\leq \widetilde t_\iota^{3\lambda}\ell_\iota^C$ and bounds each algebraic increment by $\widetilde t_\iota^{-1/2+5\lambda}\ell_\iota^C$. In the projection on the active coefficients the spatial term at wall $3$ vanishes. At walls $1,2$ the transverse cost relative to $X$ is at most $\ell_\iota^{A_2}\widetilde t_\iota^{2\lambda}$, multiplied by $\|\ve_3(l_\iota)-X\|\lesssim\widetilde t_\iota^{-\kappa}$. Indeed the unvaried difference at $x_*$ is bounded by the sum of the frame increments from $\iota$ to $i-1$, and the positive orders use the inductive frame bound, including the variation. Thus~\eqref{eq:three-angular-increment} still holds with the new weights. Summation as in Step~{\bf 3} of that proof gives the same positive bounds $\ell_\iota^{-3}$ and $\widetilde t_\iota^{-\kappa}$ for the three wall coefficients and the two frame matrices. Indeed $1/2-5\lambda>1/4$, and $1/2-16\lambda>16\kappa$ for the initial comparison.

\vskip.2cm
\noindent{\bf 2.} \emph{The moments.}
At the first entrance of the alternation we weight $\tau$ by $D_{\rm in}^{\lambda}$ and use the last weight of~\eqref{eq:three-moment-radii} for $\omega$. Use $r_0$ in $X$ and $r_0\ell_i^{-A_2}D_{\rm in}^{-2\lambda}$ transversely. Multiplication by the $\tau$ weights brings these radii within~\eqref{eq:three-moment-radii}. Increase $A$ in $r_0$ if necessary. The positive unvaried spatial sums of $\sqrt D\,u_h$ are then smaller than half their absolute point values for every local $h$, by the velocity calculation in Step~{\bf 1} and $2u_h=2u_1+(h-1)d$. Indeed the nonzero point values have inverse at most $\ell^C$, the number of terms is polynomial in $\ell$, and each positive spatial order gains the ratio $r_0/\varrho_i$. The variation is estimated separately by the inverse identity. The same inversion for $C_1$ uses its active margin and Step~{\bf 1}.

We attach the power of $\tau$ to the full spatial order of each input before taking any derivatives of the moments. Thus shifting a list by one entry already counts the extra derivative. The operator $v_*E$ still costs at most a power of $\ell$ over the orders in use. The extra cost of a transverse derivative is absorbed by the bound on $E-X$. The coefficients $H,V,\vT_3$ in~\eqref{eq:three-initial-series} carry at least one factor $v_*$ after scaling, so their cost is bounded as well. Hence the proof of~\autoref{prop:three-moment-small} applies in the weighted algebra. At fixed $w,k$ the cost is at most $\ell^{C(w+k)}$ before returning to the observation radius.

\vskip.2cm
\noindent{\bf 3.} \emph{Removing the weights.}
A moment of index $j$ uses at most $j+1$ spatial derivatives of the incoming fields before the outer derivatives. Here $b$ counts derivatives distributed over all inputs, including the frame coefficients, and the variation adds no spatial order. Indeed in the recurrence an application of $E$ raises the index by one and the indices add in the quadratic products. The corresponding bound is $m$ for $\nu_m$. Hence $b\leq w+k$ and in~\eqref{eq:three-moment-history} also $q\leq w+k$. As $|\Omega_X|\leq1$, the cost after removing the weights and changing back to the fixed fields is at most
\be
 \ell^{C(w+k)}(D^{-\eta/2+2\lambda})^k D_{\rm in}^{-\lambda(b-q)} .
\ee
This estimate uses the sum of the weighted norms, so one takes the largest conversion factor over the indicated indices. Since $\log D_{\rm in}\geq(\log D)/2$, the factor $D_{\rm in}^{-\lambda(b-q)}$ is at most $\ell^{-\lambda M(w+k)/2}$ in~\eqref{eq:three-moment-history}. Taking $\lambda M/2>C+2$ and using $2\lambda<\eta/4$ proves the assertion. For~\eqref{eq:three-terminal-pure} apply the same estimate with one more $v_*E$ and use the coefficient count of~\eqref{eq:three-moment-scale}.
\end{proof}

Consequently the remaining terms in~\eqref{eq:three-moment-remaining} satisfy simultaneously
\bel{eq:three-moment-window}
 w>c_\eta(k+\chi_h)\log D/\log\ell,\qquad
 q>b-M(w+k)\log\ell/\log D .
\ee
The second restriction matters for a large number of derivatives at the first entrance. For instance, for the highest derivative in~\eqref{eq:three-terminal-pure}, $b=m$ and $w=m$, so all but $O(m\log\ell/\log D)$ of these derivatives must be matched by powers of the angular derivative, counted with multiplicity. There is no upper bound on $q$ by $b$ since the earlier evolution can also produce such powers. For terms with few derivatives at the first entrance this restriction alone gives little information.

\paragraph{The angular derivative and the two transverse directions.}
We can now separate the entrances where all degrees of the angular derivative are summable. At the other entrances we use the same angular derivative to choose the two directions for~\eqref{eq:three-moment-remaining}. In the notation of~\autoref{prop:three-moment-history} let $\Omega_Y$ denote~\eqref{eq:three-angle-flight} at $(l_i,x_*)$ for any fixed field $Y$, and recall that $X=\overline E_i$. The exponent $A_2$ is the one in Step~{\bf 1} of~\autoref{prop:three-angular-orders}.

\begin{corollary}[The last passage and the transverse derivatives on an alternation]\label{cor:three-angular-split}
In the setting of~\autoref{prop:three-moment-history} one has the following alternatives.
\bei
\item If $2|\Omega_X|\leq\ell^{-A_2}$, then the positive sums for $\log|g_h|$ through total order $J-1$ at $r$ are at most $D^{-\eta/4}$ for all $h$. Moreover
\bel{eq:three-angular-terminal}
 |D_{m,*}(0)|^2\,\big\|\bigl([\zeta^{m-1}]\mathscr R_1\bigr)^{<J-1}\big\|_r
 \lesssim \ell^C .
\ee
Both bounds include the first variation and are uniform in the length of the alternation.
\vskip.2cm
\item Otherwise, for $a=1,2$ let $Z_a$ be $\ve_a$ frozen at $(l_i,x_*)$ in the fixed frame. One can use the two directions
\bel{eq:three-angular-plane}
 Y_a=Z_a-(\Omega_{Z_a}/\Omega_X)X
\ee
in the first test of~\eqref{eq:three-moment-remaining}, keeping all coefficients fixed under variation. For the transverse derivatives of order one it suffices to estimate the difference
\bel{eq:three-angular-pair}
 rY_a\log|g_{h-1}g_h|=rY_a\log\bigg|\frac{\Delta_{h-2}\Delta_{h-3}}
                                      {\Delta_{h-4}\Delta_{h-1}}\bigg|,
 \qquad 3\leq h\leq m,
\ee
by a fixed power of $\ell$, with $a=A_h$ for $h<m$ and $a=1,2$ for $h=m$. Here the indices $h$ are local. For the variation alone one uses the same difference with the variation weight in place of $r$ at every $h$.
\eei
\end{corollary}

With the alternative margin~\eqref{eq:elephant-stop}, one must estimate $\|C_i\|_{i,*}/|C_i(x_*)|$ before inversion. No fixed power of $\ell_i$ dominates $\exp((\log\widetilde t_i)^\chi)$.

\phantomsection\label{rates:use:26347}

\begin{proof}
\noindent{\bf 1.} \emph{Summing all angular powers.}
At the last entrance the angular derivative for $\overline E_j$ differs from $(-1)^{j-i}\Omega_X$ by at most $D^{-1/2}\ell^C$. Indeed for the fixed field $X$ the sign changes up to rapidly decreasing errors. The frame changes by at most $D^{-1/2}\ell^C$ by the sum of its increments, and~\autoref{lem:three-common-angular} bounds the angular form on the fixed fields. Thus in the first case its modulus at $j$ is at most $\ell^{-A_2}$. At every earlier entrance $\iota$ we evaluate at the same frozen number $\Omega_{\overline E_j}(l_j,x_*)$. Its modulus is at most $\ell_\iota^{-A_2}$, precisely the weight per degree in Step~{\bf 1} of~\autoref{prop:three-angular-orders}. This places no smallness requirement on the angular derivatives in the successive moving frames. We can therefore evaluate the entire polynomial in Step~{\bf 4} of that proof. In particular at the entrances of the alternation we obtain positive sums at most $\ell^C D^{-\eta/2}$ for $\log|g_h|$ at $r$, by restriction on spatial orders and the factor $r/r_0$ on the variation. The comparison with the dominant transfer applies after evaluation, as in that proof.

The same calculation before restriction gives norms bounded by $\ell^C$ for $\sqrt D\,g_h$ at a common radius $D^{-1/2}\ell^{-C'}$ for $C'$ large. A spatial derivative through the orders in use costs at most $\sqrt D\,\ell^C$ there on passing to half the radius. Thus $\|Eg_m\|_r\lesssim\ell^C$ through order $J-2$, also when the frame varies. In~\eqref{eq:three-terminal-scalar} the other two terms cost at most $\ell^C$. Finally $D_{m,*}(0)^2/D_m(0)^2$ has bounded norm by exponentiation since $mD^{-\eta/4}=o(1)$. This proves~\eqref{eq:three-angular-terminal}.

\vskip.2cm
\noindent{\bf 2.} \emph{The plane on which the angular derivative vanishes.}
In the second case the change to $X,Y_1,Y_2$ and its inverse cost at most a fixed power of $\ell$. We work throughout in these fields. Relative to the original norm this costs at most $\ell^{Ck}$ at total order $k$, absorbed by one restriction of the radius by $\ell^{-P}$. In the mixed derivative induction following~\eqref{eq:three-moment-remaining} the coefficients of a bracket and those of $E-X$ incur at most a further fixed power of $\ell$ in this basis. The latter difference still has zero unvaried value. Thus the same induction applies, increasing $P$ before starting and allowing for the final conversion back to the fixed fields. The small index estimates used there also absorb $\ell^{Ck}$ by restriction.

\vskip.2cm
\noindent{\bf 3.} \emph{The two adjacent entrances.}
The identity~\eqref{eq:three-angular-pair} follows from~\eqref{eq:three-moment-product}. Its right side is the difference of the two sums in~\eqref{eq:three-moment-transverse} with indices $h-2$ and $h-1$, multiplied by $r$. Write $B=\max_{a=1,2,\ h<m} r|Y_a\log|g_h||$. At a completed entrance $h<m$, \eqref{eq:three-completed-direction} bounds the derivatives along $E$ and $\ve_{3-A_h}(l_h)$ by $\sqrt D\,\ell^C$, using also the speed estimate. Replacing the latter field by $Z_{3-A_h}$ costs at most $D^{-1/2}\ell^C$ times the size of the full gradient, by the frame increment bound. Hence
\be
 r|Y_{3-A_h}\log|g_h||\lesssim\ell^C+D^{-1/2}\ell^C B .
\ee
Since $3-A_{h-1}=A_h$, subtraction in~\eqref{eq:three-angular-pair} gives the same estimate for the missing direction at $3\leq h<m$. The first two entrances already have both bounds by the estimates at $r_0$. Taking the maximum absorbs the term with $B$. At $m$ we use both differences and the two bounds just obtained at $m-1$. For the variation, successive subtraction costs at most a factor $m$ by the triangle inequality. These bounds give the required first derivatives of the normalized determinants by~\eqref{eq:three-moment-product}, since $m$ is bounded by a power of $\ell$.
\end{proof}

\subsection{Cancellation of the common scale of the incoming velocities}
\label{subsec:three-remove-scale}
The choice of the plane in~\eqref{eq:three-angular-plane} gives a cancellation in the two signed sums in~\eqref{eq:three-angular-pair}. It is useful to perform it before expanding either sum. At the first entrance put
\bse
\bel{eq:three-common-speed-scale}
 \vartheta=\frac{\vbtot(l_i)}{\vbtot(l_i,x_*)},\qquad
 \vartheta_{A_1}=\frac{C_1}{C_{1,*}},\qquad
 \vartheta_{3-A_1}=\frac{\vartheta}{\vartheta_{A_1}},
\ee
freezing both point values. In the following calculation the letter $p$ counts differentiations along $E$ inside the transfer. On the first entrance lists make the substitutions
\bel{eq:three-common-input-scale}
 E^p(\vb,T,S,V)\ \longmapsto\
 \bigl(\vartheta^{-1} E^p\vb,\ \vartheta_1^{-1} E^p T,\
       \vartheta_2^{-1} E^p S,\ \vartheta_1 E^p V\bigr),\qquad p\geq0 ,
\ee
\ese
leaving the lists for $H,\vT_3$ unchanged. Each multiplier acts \emph{after} taking the indicated derivatives. Outer spatial derivatives and the variation differentiate the multipliers as well.

Denote the outputs by a tilde. For every $h\geq2$ the exact identities are
\bel{eq:three-common-pair-scale}
 \widetilde g_{h-1}\widetilde g_h=\vartheta^{-1}g_{h-1}g_h,\qquad
 \frac{\widetilde{Eg_m}}{\widetilde g_m}=\frac{Eg_m}{g_m}.
\ee
Here $\widetilde{Eg_m}$ denotes the output for the inner derivative. Differentiating $\widetilde g_m$ afterwards would also differentiate the multiplier. To check the scaling, give the inner shift zero action on the multipliers. It then commutes with rescaling on the input lists and obeys the product and quotient rules. Since $u_i$ is linear in the incoming velocity, its multiplier is $\vartheta^{-1}$. At wall $1$ the multiplier of $g_h$ is $\vartheta_2^{-1}$ and both terms in the change of $S$ have that multiplier. At wall $2$ the multiplier of $g_h$ is $\vartheta_1^{-1}$, so $Vg_h^2$ scales like $T$ and $Vg_h$ is unchanged. This proves~\eqref{eq:three-common-pair-scale} by induction in~\eqref{eq:three-physical-step}, without carrying out the last reflection. For an outer derivative $Y$ the identity reads
\be
 Y\log|g_{h-1}g_h|=Y\log|\widetilde g_{h-1}\widetilde g_h|+Y\log\vartheta .
\ee
Hence the entire contribution of the common scale to the logarithmic derivative of each pair is just the logarithmic derivative of $\vartheta$, independently of $h$. Its weighted cost is bounded by the first entrance estimates and~\eqref{eq:three-log-speed}, since $\vbtot\gtrsim|u_1|$.

In the second case of~\autoref{cor:three-angular-split}, $Y_a(\vb/\vartheta)$ vanishes at the center of the first entrance up to rapidly decreasing errors. Indeed $\Omega_{Y_a}=0$ and the cross product identity in Step~{\bf 3} of~\autoref{lem:three-common-angular} implies that $Y_a\vb$ is proportional to $\vb$ to this accuracy. The common factor is $Y_a\log\vbtot$. Thus all the normalized speeds have zero transverse derivative to this accuracy, since they are fixed linear forms of $\vb/\vartheta$. Also $C_1/\vartheta_{A_1}=C_{1,*}$. The errors remain rapidly decreasing in~\eqref{eq:three-angular-pair}, since the cost of the individual differentiated terms in~\eqref{eq:three-moment-transverse} is at most $\ell^{Cm}$ by Step~{\bf 2} of~\autoref{prop:three-moment-small}. This eliminates the terms in which $Y_a$ acts on the entries for $\vb$ and $C_1$ with $p=0$. This cancellation concerns the first spatial derivative at fixed data. The plane is frozen under variation, so differentiating in the data does not preserve the vanishing of the angular derivative in general. Terms with $p\geq1$ still involve transverse derivatives.

\section{Gevrey radii and estimates at the last entrance}\label{sec:hd-radius}
\subsection{The Gevrey radius and the derivatives at the last observed entrance}
\label{subsec:three-observed-radius}

A loss at every inversion would affect even the first derivative. We can instead compute one scalar at each entrance and take the norm after the signed summation. We use $r_0=D^{-1/2}\ell^{-A}$ from~\autoref{cor:three-mean-extension}, independently of the radius in the energy estimate.

\begin{lemma}[A common radius for the transverse derivatives and the last passage]\label{lem:three-common-entrance-radius}
In the setting of~\autoref{lem:three-observed-orders} let $J\geq2$ be as in~\eqref{eq:three-jet-cut}. Write the matrix in the basis~\eqref{eq:three-frozen-basis}, with the row factors and the last row specified there, in block form with scalar last entry $d_h$. For $1\leq h\leq m$ put
\bse
\bel{eq:three-block-scalar}
 M_h=\begin{pmatrix}I+A_h&b_h\\ c_h&d_h\end{pmatrix},\qquad
 s_h^{[k]}=\Bigl(d_h-c_h\sum_{j=0}^{k-2}(-A_h)^j b_h\Bigr)^{[k]} .
\ee
Here $[k]$ denotes total order $k$, the sum is empty for $k<2$, and the correction is zero for a matrix of size one. One uses the two complementary directions and the variation for $h<m$, and all directions for $h=m$. With $\chi_h=\mathbf1_{\{h=m\}}$ set
\bel{eq:three-block-cost}
 \mathcal B=\max\Bigl(1,\max_{\substack{1\leq h\leq m\\1\leq k+\chi_h<J}}
    \|s_h^{[k]}\|_{r_0}^{1/(k+\chi_h)}\Bigr),\qquad
 r'=\frac{r_0}{8(1+m)^2\mathcal B}.
\ee
\ese
At $r'$ the positive orders below $J$ of every $\log|g_i|$, $2\leq i\leq m$, in the complementary directions including the variation have norm at most $1/(1+m)$. The left side of~\eqref{eq:three-terminal-test} at $r'$ is at most $2\mathcal B$. In particular $\mathcal B\lesssim D^{\eta/2}\ell^{C_0}$ would suffice for the conclusions of~\autoref{prop:three-low-orders}, including an interrupted last bounce.
\end{lemma}

\begin{proof}
\noindent{\bf 1.} \emph{Cancellation of the preceding determinant.}
By the orthogonality in Step~{\bf 1} of~\autoref{prop:three-moment-small}, $A_h,b_h,c_h$ vanish at $x_*$. This includes the modified last row, even if $\kappa_m(x_*)=0$. Hence~\eqref{eq:three-block-scalar} gives exactly the derivatives of the Schur complement $d_h-c_h(I+A_h)^{-1}b_h$. Indeed the two outside factors already have positive order. The leading block is the matrix for $h-2$ with the same parity, with determinant one for an empty block. By~\eqref{eq:three-moment-exact} we obtain
\bel{eq:three-block-ratios}
 s_h=\frac{\widehat\Delta_h}{\widehat\Delta_{h-2}}\quad(h<m),\qquad
 s_m=\frac{\mathcal T_m}{\widehat\Delta_{m-2}}
    =(-1)^{m-1}D_{m,*}(0)^2[\zeta^{m-1}]\mathscr R_1 .
\ee
These are identities through the indicated orders. In particular we need no estimate on a product of inverse determinants. By~\eqref{eq:three-moment-product} we have $g_2/g_{2,*}=1/s_1$ and
\be
 \frac{g_{h-1}g_h}{g_{h-1,*}g_{h,*}}=\frac{s_{h-2}}{s_{h-1}}
 \qquad(3\leq h\leq m).
\ee

\vskip.2cm
\noindent{\bf 2.} \emph{One restriction of the radius.}
Each term of order $k$ gains $(r'/r_0)^k$, also for a variation by the convention of~\autoref{prop:three-low-orders}. Summing the geometric series gives a norm at most $1/(7(1+m)^2)$ for the positive orders of $s_h$ when $h<m$, and at most $2\mathcal B$ for $s_m$ including its value. Since $s_{h,*}=1$ for $h<m$, the logarithmic series costs at most twice the first bound. Successive subtraction in the preceding identities costs at most $2m$ such bounds. Finally if $\mathcal B\lesssim D^{\eta/2}\ell^{C_0}$, then $r'\geq D^{-1/2-\eta/2}\ell^{-P}$ for some fixed $P$. Increasing $P$ absorbs the powers of $\ell$ in the induction following~\eqref{eq:three-terminal-test}. The strict choice of $C_\eta$ in~\eqref{eq:three-jet-cut} allows this reduction.
\end{proof}

The remaining difficulty is already visible at $k=0$ for $h=m$ and $k=1$ for $h<m$. There is no matrix correction at these orders. The two signed expressions are exactly~\eqref{eq:three-moment-scalar} and~\eqref{eq:three-moment-transverse}. To see the cost of taking absolute values, let $M$ be the maximum of one, the norms at $r_0$ through order $J-1$ of the moments, $\kappa_m,\nu_m$, and the numbers $|G_{i,*}|$ for $2\leq i\leq m$. By~\eqref{eq:three-moment-scale} the sum of absolute coefficients of each $Q_i$ is at most $\prod_{i=2}^m(1+|G_{i,*}|)$. Thus the maximum row sum of entry norms is at most the first bound below, up to a constant. In positive order $k$ each product in~\eqref{eq:three-block-scalar} has at most $k$ factors of positive order. Taking the roots in~\eqref{eq:three-block-cost} gives
\bel{eq:three-block-majorant}
 \mathcal B\lesssim (1+m)M^2
   \prod_{i=2}^m\Bigl(1+\frac{|u_i(x_*)|}{2|u_m(x_*)|\,|C_i(x_*)|}\Bigr)^2
 \leq \ell^{Cm}
\ee
by Step~{\bf 2} of~\autoref{prop:three-moment-small}. For $\beta>2$ this estimate does not give the required power of $D$ throughout the allowed range of $m$. In particular the scalar $s_{m,*}$ is unchanged by any reduction of the energy radius. A uniform estimate must also control the signed derivatives in~\eqref{eq:three-terminal-pure}.\par

\paragraph{Derivatives acquired before the alternation.}
We can discard part of the earlier evolution even when every derivative is accompanied by an angular factor in~\eqref{eq:three-moment-window}. It is useful to differentiate the determinant quotient once before estimating the preceding derivatives. This keeps the cost of the earlier evolution independent of the number of differentiated rows.

For the next calculation let $W_{h,a}=[z^a](z^{h-1}P_h(1/z)^2)$, now using the \emph{unfrozen} coefficients of $P_h$ with $v_*$ fixed. For any one of the indicated derivatives $X$, including a variation, we have
\bse
\bel{eq:three-moving-minor}
 X\log|s_h|=G_{h+1}\sum_{a=0}^{h-1} W_{h,a}\,X\mathfrak m_a\quad (h<m),
\ee
\bel{eq:three-moving-last}
 s_m=P_{m,*}(0)^2\nu_m+
 \kappa_m\frac{P_{m,*}(0)^2}{P_m(0)^2}\sum_{a=0}^{m-2}W_{m,a}\,\mathfrak m_a .
\ee
\ese
Indeed the trace calculation in~\eqref{eq:three-moment-transverse} holds at every base point since the normalizations of the determinants are constant under $X$. For the second identity the kernel of the fraction stopped at $m$ gives $\sum_{a=0}^{m-2}W_{m,a}\mathfrak m_a=-P_m(0)^2\mathfrak m_{m-1}^{(m)}$. We conclude by Step~{\bf 2} of~\autoref{lem:three-moment-readout}. These identities can now be differentiated in the prescribed order.

\begin{lemma}[Contribution of earlier spatial derivatives to the last passage]\label{lem:three-earlier-time-weight}
Use the induction following~\eqref{eq:three-terminal-test} at total order $1\leq k<J$. Take derivatives of total order $k-1$ on the right of~\eqref{eq:three-moving-minor} and~\eqref{eq:three-moving-last}. In the moments and $\nu_m$ alone, write each fixed spatial derivative of positive order $b$ of $F=(\vS,\vT,P,P^{-1})$ at the first entrance $l_i$ as the sum of its value at $l_1$ and its successive increments through $l_i$, here in the original numbering. Include all walls and apply the same rule to the varied fields. For each such factor use the index $p$ of the later endpoint of the increment, with $p=1$ for the initial value.

For any fixed $B>0$, the sum of the norms of the contributions satisfying
\bel{eq:three-earlier-time-weight}
 \sum_{\text{factors}} b\log(D/\widetilde t_p)\geq C_B\,m\log\ell
\ee
is at most $\ell^{-Bm}$ for a sufficiently large $C_B$ independent of $m,k,D$. One uses the weights of total order $k$ for the first identity and $k-1$ for the second. The conclusion includes a last entrance without an observed exit.
\end{lemma}

\begin{proof}
\noindent{\bf 1.} \emph{The earlier radii.}
Give the factor of order $b$ ending at $p$ weight $(D/\widetilde t_p)^{b/2}$. We sum the norms over the choices of these factors, multiplying their weights in products. The resulting estimates obey the same product rule. Step~{\bf 1} of~\autoref{lem:three-last-extension}, applied separately at each $p\leq i$ with no subsequent transfer, bounds $F(l_p)$ by $\ell^C$ at $R_p/2$. This includes the variation divided by $C_L\varepsilon D^\Gamma$, increasing $\Gamma$ once. The same bound holds for the increment since $R_{p-1}\geq R_p$. With $A$ sufficiently large,~\eqref{eq:three-observation-weights} gives
\be
 r_0\sqrt{D/\widetilde t_p}=\ell^{-A}/\sqrt{\widetilde t_p}\leq R_p/2
 \qquad(p\leq i).
\ee
Summing over the at most $\ell^C$ choices of endpoint still costs only a fixed power of $\ell$. By increasing $A$ the positive spatial orders gain any prescribed fixed inverse power of $\ell$. We leave the undifferentiated fields unchanged. In particular the geometric series for $1/C_1$ in local indices still converges in this estimate.

\vskip.2cm
\noindent{\bf 2.} \emph{The two signed sums.}
In Step~{\bf 2} of~\autoref{prop:three-moment-small} we may therefore use these weighted sums for the input derivatives of $F$. The velocity lists are unchanged. Each occurrence of $E$ is expanded in the fixed frame before assigning the weights. Equivalently we estimate the shifted input lists, for which the cost of $v_*E$ is still at most $C|v_*|\ell^C(N+1)^{s_*}/r_0$ through the required orders. Indeed the weight is assigned according to the final order on each input, and is already included in its norm at $r_0$. Thus the moments of index $a$ cost at most $\ell^{C(a+1)}$ and $\nu_m$ at most $\ell^{Cm}$.

We keep the other factors in~\eqref{eq:three-moving-minor}--\eqref{eq:three-moving-last} together. At the induction radius the positive sums for $\log|g_h|$, $2\leq h\leq m$, through order $k-1$ are at most $(1+m)^{-1}$. Hence each $G_h$, $2\leq h\leq m$, and its inverse cost at most $\ell^C$ there. The recurrence~\eqref{eq:three-moment-scale} bounds the sum of the coefficient norms of $P_h$ by $\ell^{Ch}$. The quotient of constant coefficients in~\eqref{eq:three-moving-last} is bounded by exponentiating twice the sum of the logarithmic increments. Restricting the moments from $r_0$ to the induction radius, the extra derivative $X$ in the first identity is counted in the weight of order $k$. The product rule now gives $\ell^{Cm}$ for each weighted sum, with no factor $k$ in the exponent. On~\eqref{eq:three-earlier-time-weight} the product of the added weights is at least $\ell^{C_Bm/2}$, which proves the assertion.
\end{proof}
In particular, for fixed $0<\lambda<1$, the terms still to be estimated use fewer than $C_B m\log\ell/(\lambda\log D)$ spatial derivatives in total on increments ending at $\widetilde t_p\leq D^{1-\lambda}$. Thus in~\eqref{eq:three-highest-incoming} the part with all $m$ spatial derivatives on a single earlier increment is negligible as soon as $\widetilde t_p\leq D/\ell^{C_B}$. The same conclusion holds when these derivatives are divided among several increments ending before that time. The estimate leaves the more recent increments and the terms involving no differentiated earlier field.\par

\begin{lemma}[A radius determined by the incoming coefficients]\label{lem:three-computed-radius}
For $m\geq3$ and $0<r\leq r_0$ let
\bse
\bel{eq:three-computed-cost}
 \mathcal L_{\rm aux}(r)=\inf_{\sigma>0}
 \Bigl(1+\sqrt{\sigma}\sum_{d=0}^{m-2}\sigma^d
            \bigl\|[\xi^d]\mathcal F\bigr\|_r\Bigr)
 \prod_{i=2}^{m}\Bigl(1+\frac{e^2|g_i^{\mathrm{rel}}(x_*)|}{\sqrt{\sigma}}\Bigr)^2 .
\ee
Use $\rho_J$ defined before~\eqref{eq:three-jet-reduction} from the orders strictly below $J$. Then
\bel{eq:three-computed-radius}
 R_{\rm aux}=\max_{1\leq J\leq N}\rho_J
       \bigl(8\mathcal L_{\rm aux}(\rho_J)\bigr)^{-1/J}
 \qquad\Longrightarrow\qquad
 \max_{2\leq h\leq m}\|\lambda_h\|_{R_{\rm aux}}\leq 3/2 .
\ee
\ese
One may use any single $J$ in place of the maximum. All these estimates hold with the variation included as in~\autoref{prop:three-low-orders}.
\end{lemma}

\begin{proof}
\noindent{\bf 1.} \emph{The coefficients of the polynomials.}
For a polynomial use the sum of its coefficient norms with weight $\sigma^d$ in degree $d$. For a consecutive list of $b$ factors the polynomial in the covering formula has weighted sum bounded by
\be
 \sigma^{b/2}\prod_i(1+\|g_i^{\mathrm{rel}}\|/\sqrt{\sigma}).
\ee
Indeed after choosing the single indices there is at most one covering of the remaining indices by adjacent pairs. Each pair contributes $\sigma$. At radius $\rho_J$ the comparison factors of~\autoref{prop:three-low-orders} cost at most $e|g_i^{\mathrm{rel}}(x_*)|$.

\vskip.2cm
\noindent{\bf 2.} \emph{The coefficient of degree $h-2$.}
Use the polynomial difference $P_{h+1}^\circ\mathcal F-D_{3:h}^\circ$ through degree $h-2$ as in that proof. It gains $(r/\rho_J)^J$ on restriction to $r$. Inductively the factors in $P_h$ have norm at most $e^2|g_i^{\mathrm{rel}}(x_*)|$ at $r$. The lengths of $P_h,P_{h+1}^\circ,D_{3:h}^\circ$ are $h-2,h-1,h-2$, respectively. Multiplying by $P_h$ and extracting the coefficient costs $\sigma^{-(h-2)}$. Thus the first product leaves just $\sqrt{\sigma}$ in front of the weighted sum for $\mathcal F$ and the second leaves one. By~\eqref{eq:three-cross-coefficient},
\be
 \|\Pi_h^{-1}-1\|_r\leq\mathcal L_{\rm aux}(\rho_J)(r/\rho_J)^J .
\ee
For $r=\rho_J(8\mathcal L_{\rm aux}(\rho_J))^{-1/J}$ the right side is at most $1/8$. Subtracting the logarithms for adjacent indices costs at most $1/2$ in total, so $\|\lambda_h\|_r\leq1+1/2$. This proves the induction starting at $g_2^{\mathrm{rel}}=g_3^{\mathrm{rel}}=1$.
\end{proof}
There is also a restriction on how often the incoming coefficients can be large. Under the first two steps of~\autoref{cor:three-mean-extension}, with only the active lower bounds on the later $C_i$, one has
\bel{eq:three-mean-growth}
 \sum_{i=2}^h\log^+|C_i(x_*)|\lesssim h\log\ell,\qquad 3\leq h\leq m .
\ee
Indeed $|g_i^{\mathrm{rel}}(x_*)|\leq\ell^C$ follows from the speed bounds, $|C_i|^{-1}\lesssim\ell$ and the bounds on $v/g_2,v/g_3$ obtained from $c_1,c_2$ at the first entrance. By the stopping identity in~\autoref{lem:three-two-fractions},
\be
 \prod_{i=2}^h (g_i^{\mathrm{rel}})^{-1}=(-1)^h[\xi^{h-2}]P_h\mathcal F .
\ee
At $x_*$ its modulus is at most $\ell^{Ch}$ by~\eqref{eq:three-mean-coefficients}. Since $C_i=(u_i/g_{b(i)})(g_i^{\mathrm{rel}})^{-1}$ and $|u_i/g_{b(i)}|\leq\ell^C$, the sum of the logarithms has the required upper bound. Their negative parts cost at most $Ch\log\ell$ by the active lower bound. In particular at most $Ch\log\ell/(\varepsilon\log D)$ of these coefficients can exceed $D^\varepsilon$ in modulus. This estimate concerns only the values at the observed entrances.\par

\paragraph{Application to the continuation criterion.}
We now apply the radius estimate, leaving the growth of shear and torsion at free times to be determined by the transfers.
To compare the finite lists, the logarithm of the accumulated error multiplier must be $o(\hsub)$ at the earliest scale used.
\phantomsection\label{rates:use:26536}
\vskip.2cm

\noindent{\bf 1.} \emph{The cost per additional derivative.}
At each entrance $j$ use the alternation observed through $l_j$, whether or not the next wall is known. Take $R_{\rm aux}$ from~\eqref{eq:three-computed-radius}. Decrease it, if needed, to the largest radius at most $R_{\rm aux}$ at which the positive orders of $\log|u_h|$, $\log|g_2|$ and $\log|g_3|$ have norm at most one each, in the same normalization. Call the resulting radius $R_{{\rm aux},j}$. For an isolated entrance or a list of length two use directly the largest radius at most $r_0$ giving this bound for $\log|C_j|$. In local indices $C_h=u_h/(g_{b(h)}g_h^{\mathrm{rel}})$ for $h\geq2$. Thus the positive orders of the last $\log|C_m|$ are bounded at $R_{{\rm aux},j}$. This construction uses the last entrance, even when it is followed by an interrupted bounce. Define
\bel{eq:three-derivative-growth}
 H_{\rm der}(t)=\max\bigl(\{1\}\cup\{R_{{\rm aux},j}^{-1}:l_j\leq t\}\bigr).
\ee
Here $H_{\rm der}$ measures a cost in the lists at $x_*$. It is distinct from $\hder$ in~\eqref{eq:inverse-radius-factor}. For logarithmic ridge thickness the comparison with the actual fields in~\autoref{aux33:cor:three-actual-string} is valid through $N=\lceil\ell^{2+\beta/2}\rceil$ for $D=\widetilde t_j$. Indeed the number of transfers and the orders are bounded by powers of $\ell$. Each transfer with polynomial amplitudes costs at most a fixed power of $D$ per differentiation in the comparison norms, absorbed by the exponential error at scales at least $D/\ell^C$. One may use the direct prescription at any entrance that is not covered by this comparison.

If $H_{\rm der}(t)\lesssim(2+t)^\nu$ with a fixed $\nu$ independent of $p,D_0$, take $p>\max(4,2\nu)$ and then $D_0>p$ as in~\autoref{subsec:three-quadratic}. Indeed at $x_*$ through~\eqref{eq:three-check-order}, the contribution at order $k$ to the second estimate of~\eqref{eq:three-weak-input} is at most
\be
 C\frac{((k+2)!)^{s_*}}{(k!)^s}\,D^{-D_0 k}H_{\rm der}(l_j)^{k+2}
 \leq D^{2\nu+o(1)}D^{-(D_0-\nu-o(1))k}.
\ee
The last comparison uses $k\leq C_*\ell^{1+\beta/2}$. The change of ball and the higher orders are treated after~\eqref{eq:three-check-order}. For the variation one must obtain polynomial growth with that variation included in the radius test. Undoing its normalization costs $C_L\varepsilon D^\Gamma r_0/R_{{\rm aux},j}$. Multiplication by $C_j$ costs at most another polynomial by the provisional bounds and the exponential series at $R_{{\rm aux},j}$. The same factorial comparison gives~\eqref{eq:three-weak-var} after increasing $D'$ and the fixed variation exponent.

\vskip.2cm
\noindent{\bf 2.} \emph{First derivatives along the reference line.}
Once the second estimate of~\eqref{eq:three-weak-input} holds, the positive orders of $\ehat\log|C_i|$ cost at most $Cz(l_i)\widetilde t_i^p$. Its oscillation on the ball is rapidly decreasing. It remains to estimate its value at $x_*$. Put
\bse
\bel{eq:three-projected-value}
 B_i=|\mathcal D_i f_i(x_*)|,\qquad
 B_i^\perp=\widetilde t_i^{-1/2}
      |\ve_{A_i}(l_i)\log|C_i|(x_*)| .
\ee
The latter field is the only one omitted from~\eqref{eq:spatial-impulse-operator}. Uniformly up to the observation we obtain
\bel{eq:three-separated-cost}
 \begin{aligned}
 M(t)&\lesssim 1+\sum_{r_i\leq t} B_i ,\\
 H_{\rm prof}(t)&\lesssim \sqrt{\widetilde t}+\sum_{l_i\leq t}
       \bigl(B_i^\perp+\ell_i^{3\beta/2}(1+ M(l_i)B_i)\bigr).
 \end{aligned}
\ee
\ese
As in~\eqref{eq:three-observed-free} the first sum uses only complete reflections. Indeed the oscillation of $\mathcal D_i f_i$ costs a polynomial times the spatial radius. For either listed direction $Y$ the identity $u_iY\log|C_i|=Yu_i+C_iYf_i$, the bound on $Yu_i$,~\eqref{eq:three-log-speed} and~\eqref{eq:three-free-comparison} give the second line. Only the free amplitude \emph{before} this transfer occurs in its summand.

It is more precise to keep the actual coefficient in the second line. Indeed, the same identity gives a sufficient bound for the second test of~\eqref{eq:three-profile-budgets}
\bel{eq:three-actual-pair-cost}
 \ell_{\log}(v)\biggl(\sqrt{2+v}+
  \sum_{l_i\le v}\Bigl(B_i^\perp+
  \frac{1+|C_i(x_*)|B_i}{\sqrt{\widetilde t_i}\,|u_i(x_*)|}\Bigr)\biggr)
 =o_L(1)\,\Xi_{\vS}(v).
\ee
In the denominator estimate one may always use $\sqrt{\widetilde t_i}|u_i|\gtrsim\ell_i^{-3\beta/2}$ under~\eqref{eq:three-log-speed}. The product in the numerator involves the same entrance. The first test of~\eqref{eq:three-profile-budgets} uses only the projected increments in~\eqref{eq:three-transfer-projection}.
We use the lower bound on $|u_i|$ only after multiplying by the actual wall coefficient.
The quadratic remainder of~\autoref{lem:corrected-three-variation} requires its own summation in Part~III.

\vskip.2cm
\noindent{\bf 3.} \emph{The direction omitted at a change of wall.}
In an alternation of walls $1,2$ use local indices and let $3\leq h\leq m$. Freeze $Y=\ve_{A_h}(l_h,x_*)$. In the dominant transfer this field is unchanged from $l_{h-1}$ to $l_h$. Indeed wall $1$ leaves the frame fixed and wall $2$ changes only $\ve_2$. Thus $Y$ occurs in $\mathcal D_{h-1}$. By~\eqref{eq:three-block-ratios} and the product formula following it, at $x_*$ we have
\bse
\bel{eq:three-pair-at-entry}
 Y\log|C_h|=Y\log|u_h|+Y\log\bigg|\frac{s_{h-1}}{s_{h-2}}\bigg|
                   -\frac{C_{h-1}}{u_{h-1}}Y f_{h-1}.
\ee
Indeed $Y\log|g_{h-1}|=-C_{h-1}Yf_{h-1}/u_{h-1}$, and the normalization at $x_*$ is frozen. Returning to the solution as in~\autoref{aux33:cor:three-actual-string}, we absorb the rapidly decreasing comparison errors and obtain
\bel{eq:three-missing-pair}
 B_h^\perp\lesssim
 \widetilde t_h^{-1/2}\biggl|Y\log\bigg|\frac{s_{h-1}}{s_{h-2}}\bigg|\biggr|
 +\ell_h^{3\beta/2}\bigl(1+M(l_{h-1})B_{h-1}\bigr).
\ee
\ese
In~\eqref{eq:three-actual-pair-cost} one can therefore charge the second term to the preceding entrance, using $|C_{h-1}(x_*)|$ in place of its majorant $CM(l_{h-1})$. The remaining term is the displayed difference divided by $\sqrt{\widetilde t_h}$. This applies also at $h=m$. Neither the derivative omitted at $h-1$ nor the exit at $h$ occurs in the estimate.

\vskip.2cm
\noindent{\bf 4.} \emph{The last entrance.}
The contribution to $B_i$ from the direction $E$ at local index $m\geq3$ is, up to the comparison error,
\bel{eq:three-projected-terminal}
 |Eg_m(x_*)|=\bigl|s_{m,*}-2C_{m-1}(x_*)-\alpha_m(x_*)g_m(x_*)\bigr|
\ee
by~\eqref{eq:three-terminal-scalar} and~\eqref{eq:three-block-ratios}. This is a signed difference of quantities computed at or before entry. The estimate~\eqref{eq:three-completed-direction} would use both free values and cannot justify this step. We now trace both differences to the first entrance.\par

\paragraph{The two differences at the last entrance.}
We give a common formula for~\eqref{eq:three-pair-at-entry} and~\eqref{eq:three-projected-terminal}. At each passage the derivative in the direction $E$ determines the next wall coefficient. Reading the same relation in reverse determines all but one of the derivatives needed at the first entrance. We can therefore subtract the known terms before estimating the derivative of highest order.

Use local indices $1,\ldots,m$ with $m\geq3$, put $\partial=D^{-1/2}E$, $\widetilde g_i=\sqrt D\,g_i$ and let $2C_0$ be the other coefficient at the first entrance. The scale $D$ is fixed. We use Taylor coefficients in the direction $\partial$ at $x_*$. For an outer derivative $\delta=D^{-1/2}Y$ we use the coefficients $\delta\partial^k f/k!$ in that order. For the given fields this varies the starting point of the integral curve. In the comparison below we prescribe the second list formally. We never commute $Y$ and $E$. In these lists~\eqref{eq:three-physical-step} reads
\bel{eq:three-backward-lists}
 \partial\widetilde g_i=2C_{i+1}-2C_{i-1}-\alpha_i g_i
 \quad(i<m),\qquad 2C_i=\frac{2\sqrt D\,u_i}{\widetilde g_i}
 \quad(1\leq i\leq m).
\ee
Here $\alpha_i$ is given by~\eqref{eq:three-product-error}, with $H$ obtained by summing the earlier changes in~\eqref{eq:three-physical-step}.

\begin{lemma}[First entrance formulas for the two derivatives at the last wall]\label{lem:three-two-terminal-derivatives}
In the dominant transfer one uses the values $\widetilde g_i(x_*)$ for $i\leq m$ and $\delta\widetilde g_i(x_*)$ for $i<m$. Form comparison lists $\widetilde g_i^\circ$ with these same values, keeping the lists of $u_i,C_0,H(l_1),V,\vT_3$ fixed. Use~\eqref{eq:three-backward-lists} for $i<m$ and take $\widetilde g_m^\circ$ constant along the curve with
\bse
\bel{eq:three-terminal-choice}
 \delta\widetilde g_m^\circ(x_*)=-\widetilde g_m(x_*)\,\delta\log|\widetilde g_{m-1}|(x_*).
\ee
Then at $x_*$, with $\Pi_m=\prod_{i=2}^m(-\sqrt D\,u_i/(2C_i^2))$, one has
\bel{eq:three-two-terminal-derivatives}
 \begin{aligned}
 s_{m,*}-2C_{m-1}-\alpha_m g_m
    &=\Pi_m\,\partial^m(\widetilde g_1-\widetilde g_1^\circ),\\
 \delta\log\bigg|\frac{s_{m-1}}{s_{m-2}}\bigg|
    &=-\frac{\Pi_m}{\widetilde g_m}\,
          \delta\partial^{m-1}(\widetilde g_1-\widetilde g_1^\circ).
 \end{aligned}
\ee
\ese
With zero in place of the right-hand side of~\eqref{eq:three-terminal-choice}, one obtains $Yg_m=\Pi_m\delta\partial^{m-1}(\widetilde g_1-\widetilde g_1^\circ)$ for any frozen direction $Y$.
\end{lemma}

\begin{proof}
We construct the comparison lists in increasing order of differentiation. The right-hand side of~\eqref{eq:three-backward-lists} at order $k$ gives the next coefficient at order $k+1$, also after applying $\delta$. Write $U_i=\widetilde g_i-\widetilde g_i^\circ$. By induction on $k$, $\partial^k U_i=0$ for $i+k\leq m$ and $\delta\partial^k U_i=0$ for $i+k<m$. Indeed the largest index on the right is $i+1$, and only $2C_{i+1}$ uses it. At the first order where the lists can differ, the product rule thus gives, for $1\leq i<m$,
\bel{eq:three-terminal-diagonal}
 \begin{pmatrix}\partial^{m-i+1} U_i\\ \delta\partial^{m-i}U_i\end{pmatrix}
 =-\frac{2C_{i+1}^2}{\sqrt D\,u_{i+1}}
 \begin{pmatrix}\partial^{m-i} U_{i+1}\\ \delta\partial^{m-i-1}U_{i+1}\end{pmatrix}.
\ee
In the second row a derivative falling on the multiplier gives zero by the unvaried identity of the preceding order. Iteration gives $\partial U_m=Eg_m$ and $\delta U_m$ from the two derivatives of $U_1$. By~\eqref{eq:three-terminal-scalar} and~\eqref{eq:three-block-ratios} this gives the first identity. With~\eqref{eq:three-terminal-choice}, the product identity after~\eqref{eq:three-block-ratios} gives $\delta U_m=-\widetilde g_m\,\delta\log|s_{m-1}/s_{m-2}|$. With the zero choice we get $\delta U_m=Yg_m$.
\end{proof}

\paragraph{Summation before differentiating the inverse wall coefficients.}
We now compute the first difference in~\eqref{eq:three-two-terminal-derivatives} by a linear recurrence. We use the later entrances only in a polynomial column and in a product of point values. All spatial derivatives act on the original fields at the first entrance. In particular we need no spatial derivative of any inverse wall coefficient in this calculation.

Keep $\partial=D^{-1/2}E$ and set $c_i=2C_i$, $p_i=2\sqrt D\,u_i$, $G_i=\widetilde g_i=p_i/c_i$ locally, with $c_0$ the opposite coefficient as in~\eqref{eq:three-backward-lists}. Write $h=\sqrt D\,d$, $w=\vT_3/\sqrt D$ and $v_{a,i}=\mathbf1_{\{A_i=a\}}V/D$. With $H$ evaluated at entrance $i$, let $\lambda_i=(H+\vT_3)/\sqrt D$ at wall $1$ and $\lambda_i=-H/\sqrt D$ at wall $2$. For a polynomial column $U(z)$ let $[\,\cdot\,]_+$ keep the nonnegative powers of $z$. We use the operator
\bse
\bel{eq:three-entrance-operator}
 \mathcal A_i U=(h+wz)\partial_z U+
 \biggl[\begin{pmatrix}
 -\lambda_i&-c_{i-1}-v_{1,i}z\\
 -c_i/z-v_{2,i}&p_i/z
 \end{pmatrix}U\biggr]_+ .
\ee
Starting with the scalar functional $R_{i,0}U=(c_i,-p_i)U(0)$, we define
\bel{eq:three-entrance-rows}
 R_{i,k+1}=\partial R_{i,k}+R_{i,k}\mathcal A_i .
\ee
\ese
Here $\partial$ differentiates only the coefficients of the functional. Thus $R_{1,k}$ uses the fields at the first entrance through order $k$. We evaluate it at $x_*$ before applying it to the column below.

\begin{lemma}[Cancellation of the lower orders at the last entrance]\label{lem:three-entrance-rows}
For the dominant transfer~\eqref{eq:three-physical-step} through entrance $m$, one sets
\bse
\bel{eq:three-entrance-column}
 \mathcal T_i(z)=\begin{pmatrix}G_i&z\\1&0\end{pmatrix},
 \qquad U_*=\mathcal T_{1,*}\cdots\mathcal T_{m-1,*}\binom{G_{m,*}}1 .
\ee
Then one has at $x_*$
\bel{eq:three-entrance-linear}
 R_{1,k}U_*=0\quad(0\leq k<m),\qquad
 Eg_m=\frac{(-1)^m R_{1,m}U_*}{\prod_{i=1}^m c_i}-c_{m-1}-\alpha_m g_m .
\ee
\ese
The numerator in the quotient is linear in $U_*$. All divisions by wall coefficients use their values at observed entrances.
\end{lemma}

\begin{proof}
\noindent{\bf 1.} \emph{One reflection.}
For $i<m$, let $\kappa_i=H/\sqrt D$ at wall $1$ and $\kappa_i=-(H+\vT_3)/\sqrt D-v_{2,i}G_i$ at wall $2$. With $\mathbf v_0=(1,0)^{\mathsf T}$, we have
\bel{eq:three-entrance-intertwine}
 \partial\mathcal T_i-\mathcal A_i\mathcal T_i+
 \mathcal T_i\mathcal A_{i+1}
 =\kappa_i\mathcal T_i+\mathbf v_0 R_{i+1,0}.
\ee
Indeed, before projection the matrix part on the left, including the derivative of $\mathcal T_i$ in $z$, equals $\kappa_i\mathcal T_i$. This follows by multiplication using $p_{i+1}=p_i+h$, $\partial G_i=c_{i+1}-c_{i-1}-\lambda_i G_i+v_{2,i}G_i^2$ and the change of $H$ in~\eqref{eq:three-physical-step}. The negative power in the unprojected action at $i$ on $\mathcal T_i U$ vanishes since $c_iG_i=p_i$. At $i+1$ the omitted column is $-z^{-1}(0,1)^{\mathsf T}R_{i+1,0}U$, which gives the last term with a plus sign.

\vskip.2cm
\noindent{\bf 2.} \emph{Successive reflections.}
Since $R_{i,0}\mathcal T_i=0$, the product rule and~\eqref{eq:three-entrance-intertwine} give, for $k\geq1$,
\bse
\bel{eq:three-entrance-triangular}
 R_{i,k}\mathcal T_i=-c_i R_{i+1,k-1}
       +\sum_{j=0}^{k-2}\gamma_{i,k,j} R_{i+1,j}
\ee
for scalar coefficients $\gamma_{i,k,j}$. Indeed the first step gives $-c_iR_{i+1,0}$. At the next step we differentiate the functional on the left, compose it also with $\mathcal A_{i+1}-\kappa_i$, and subtract $(R_{i,k}\mathbf v_0)R_{i+1,0}$. Only the leading term can raise the maximal index. At the last entrance $R_{m,0}$ annihilates $(G_m,1)^{\mathsf T}$ and
\bel{eq:three-entrance-last}
 R_{m,1}\binom{G_m}1=-c_m\bigl(Eg_m+c_{m-1}+\alpha_m g_m\bigr).
\ee
\ese
Iterating~\eqref{eq:three-entrance-triangular} therefore removes every lower order term and proves~\eqref{eq:three-entrance-linear}.
\end{proof}

\paragraph{Summation along successive diagonals.}
We now use all the shorter alternations with the same first entrance. Multiplication by $z$ relates two consecutive columns. When we commute this multiplication through the rows, the incoming speeds occur in ratios that cancel on each diagonal. This allows us to remove a growing number of orders from the last sum.

Write $R_k=R_{1,k}$ and let $U_{j,*}$ denote~\eqref{eq:three-entrance-column} stopped at $j$, with $U_{0,*}=(1,0)^{\mathsf T}$. In the expansion of a row we assign a weight to each factor at the first entrance according to
\bel{eq:three-row-weights}
 \begin{array}{c|cccc}
 F & c_0,c_1 & p_1,h & \lambda_1,w & V/D\\ \hline
 \text{weight of }\partial^b F &b&\max(b-1,0)&b+1&b+2 .
 \end{array}
\ee
We add these weights in products. In particular, first derivatives of the normal speeds have weight zero, whatever their number. We suppress the star on scalar values at $x_*$.

\begin{proposition}[Summation of the lower orders before the last reflection]\label{prop:three-diagonal-sums}
In the setting of~\autoref{prop:three-low-orders}, for $\beta>2$ and $1\leq r<m$, one has in the dominant transfer
\bel{eq:three-diagonal-sums}
 \biggl|Eg_m-
 \frac{(-1)^m\prod_{i=m-r+1}^m G_i}{\prod_{i=1}^m c_i}\,R_m U_{m-r,*}\biggr|
 \leq\ell^{Cr} .
\ee
Every term of the row acting on the shorter column has weight at least $r$. The constant is independent of $m,r$ and the truncation order. One needs no value after entrance $m$.
\end{proposition}

\begin{proof}
\noindent{\bf 1.} \emph{Multiplication by $z$.}
Set $\mathcal Z U=zU$ and $\mathbf v_1=(0,1)^{\mathsf T}$. Multiplication by $z$ restores the coefficient of $z^{-1}$ omitted in~\eqref{eq:three-entrance-operator}. Thus
\bse
\be
 [\mathcal A_1,\mathcal Z]=h\,{\rm Id}+w\mathcal Z-\mathbf v_1R_0,
 \qquad R_0\mathcal Z=0 .
\ee
By~\eqref{eq:three-entrance-rows}, before evaluation at $x_*$, we have
\bel{eq:three-row-commutator}
 R_k\mathcal Z=\sum_{a=1}^k\gamma_{k,a}R_{k-a},
 \qquad \gamma_{k,1}=p_k+h,\qquad
 \gamma_{k,2}=c_0c_1+\sum_{i=1}^k\partial p_i+w\sum_{i=2}^k p_i
 \quad(k\geq2).
\ee
\ese
Indeed $R_1\mathcal Z=p_2 R_0$ and $R_1\mathbf v_1=-\partial p_1-c_0c_1$. For $2\leq a\leq k$ the product rule gives, with absent entries zero,
\be
 \gamma_{k,a}=\gamma_{k-1,a}+(\partial+w)\gamma_{k-1,a-1}
                       -\mathbf1_{\{a=k\}}R_{k-1}\mathbf v_1 .
\ee
Consequently $|\gamma_{k,a}|\leq\ell^{Ca}$ for $k\leq m$. To see this, the first entrance bounds give $|\partial^b F|\leq\ell^{C(b+1)}$ for the fields in~\eqref{eq:three-row-weights} through order $m$. In~\eqref{eq:three-entrance-rows} each step adds one factor or one differentiation. On either constant column $\mathbf v_0=U_{0,*}$ or $\mathbf v_1$ each step has at most $C(m+1)$ choices, with numerical factors of size at most $C(m+1)$, since the degree in $z$ never exceeds $m$. Thus $|\partial^b(R_k\mathbf v_i)|\leq\ell^{C(k+b+1)}$ for $k+b\leq m$. In the recurrence for $\gamma_{k,a}$ we first sum in $k$ at fixed $a$, then decrease $a$ by one. This costs at most $m$ choices per decrease and at most $a-1$ further differentiations in total. The count $m\leq\ell^C$ proves the bound.

\vskip.2cm
\noindent{\bf 2.} \emph{The observed columns.}
For $0\leq j\leq k<m$ put
\bse
\bel{eq:three-row-known}
 \mathfrak d_{k,j}=\frac{(-1)^k R_k U_{j,*}}
       {\prod_{i=1}^{j+1}c_i\prod_{i=j+2}^{k+1}p_i}.
\ee
By~\eqref{eq:three-entrance-linear} we have $\mathfrak d_{k,k}=1$ and $R_k U_{j,*}=0$ for $k<j$. The column recurrence is $U_{j+1,*}=G_{j+1}U_{j,*}+\mathcal Z U_{j-1,*}$ for $j\geq1$. Apply $R_k$ and use~\eqref{eq:three-row-commutator}. For $1\leq j<k<m$ the factor $p_{k+1}$ cancels exactly, giving
\bel{eq:three-row-diagonals}
 \mathfrak d_{k,j}-\mathfrak d_{k-1,j-1}
 =\frac{\mathfrak d_{k,j+1}}{G_{j+1}G_{j+2}}
  -\sum_{a=2}^{k-j+1}
    \frac{(-1)^a\gamma_{k,a}}{\prod_{i=k+2-a}^{k+1}p_i}\,\mathfrak d_{k-a,j-1}.
\ee
\ese
The right-hand side uses only smaller differences of indices. For instance $\mathfrak d_{k,k-1}-\mathfrak d_{1,0}$ is the sum of $(c_i c_{i+1}-\gamma_{i,2})/(p_i p_{i+1})$ for $2\leq i\leq k$. In general,
\bel{eq:three-row-diagonal-bound}
 |\mathfrak d_{k,j}|\leq\ell^{C(k-j)}\qquad(0\leq j\leq k<m).
\ee
Indeed $|\mathfrak d_{k,0}|\leq\ell^{Ck}$ by Step~{\bf 1} and the speed bounds. In summing~\eqref{eq:three-row-diagonals} along a diagonal there are at most $m$ steps. The first term decreases the difference by one at cost $\ell^{C_0}$. The summand of index $a$ decreases it by $a-1$ at cost $\ell^{C_0a}$. Since $a\leq2(a-1)$, induction with a sufficiently large exponent absorbs both the number of steps and the sum over $a$ at each decrease.

\vskip.2cm
\noindent{\bf 3.} \emph{The last row.}
We do not extend~\eqref{eq:three-row-known} to $k=m$. For $m-r+1\leq j\leq m$, apply~\eqref{eq:three-row-commutator} directly to the second term of $U_{j,*}=G_j U_{j-1,*}+\mathcal Z U_{j-2,*}$. We obtain
\be
 \frac{|R_m U_{j,*}-G_j R_m U_{j-1,*}|}{\prod_{i=1}^m|c_i|}
 \leq\sum_{a=1}^{m-j+2}|\gamma_{m,a}|
   \frac{\prod_{i=j}^{m-a+1}|p_i|}{\prod_{i=j}^m|c_i|}
   |\mathfrak d_{m-a,j-2}|
 \leq\ell^{C(m-j+1)} .
\ee
Here $\gamma_{m,1}=p_m+h$ occurs only as a multiplier. Iteration and~\eqref{eq:three-entrance-linear} prove~\eqref{eq:three-diagonal-sums}, since each $G_i$ and $c_{m-1}+\alpha_m g_m$ costs at most a fixed power of $\ell$.

\vskip.2cm
\noindent{\bf 4.} \emph{The remaining derivatives.}
Number the monomials $(z^l,0)^{\mathsf T}$ and $(0,z^l)^{\mathsf T}$ by $2l$ and $2l+1$. The largest index in $U_{m-r,*}$ is $m-r$. Composition of a row with a term of~\eqref{eq:three-entrance-operator} containing $c_0,c_1$ increases the index read by one. The changes for $p_1,h$, for $\lambda_1,w$ and for $V/D$ are respectively $2,0,-1$. A spatial differentiation leaves the index unchanged. Thus for a term of $R_m$ reading index $j$ its weight in~\eqref{eq:three-row-weights} equals
\be
 m-j+\#\{\text{undifferentiated factors from }p_1,h\}\geq r .
\ee
Indeed this equality holds for both terms of $R_0$, and differentiating an undifferentiated speed removes it from the count. This proves the last assertion.
\end{proof}

\subsection{Derivatives acquired before the alternation}
Fix $0<\epsilon<1/3$. For large $D$ we choose
\bel{eq:three-diagonal-depth}
 r=\bigg\lfloor c_\epsilon\frac{\log D}{\log\ell}\bigg\rfloor
\ee
with $c_\epsilon>0$ small enough that the error in~\eqref{eq:three-diagonal-sums} is at most $D^\epsilon$. If $m\leq r$,~\eqref{eq:three-entrance-linear} itself gives $|Eg_m|\lesssim D^\epsilon$ by the row bound in Step~{\bf 1} of~\autoref{prop:three-diagonal-sums} and the column recurrence, decreasing $c_\epsilon$ once. For $m>r$ denote by $\mathcal S_{m,r}$ the signed term subtracted in~\eqref{eq:three-diagonal-sums}. We expand each $\partial$ in the fixed frame. For $F=(\vS,\vT,P,P^{-1})$ we use the decomposition of~\autoref{lem:three-earlier-time-weight}, including wall $3$. Fix $0<\lambda<1$. With the original index $i$ of the first entrance in the alternation, split each fixed derivative of $F(l_i)$ of positive order $b$ into its value at the last entrance $p\leq i$ with $\widetilde t_p\leq D^{1-\lambda}$ and its increment since then. We call the latter part recent. When using the angular expansion starting at $i_0$ we take $p\geq i_0$. If there is no such $p$ we count the whole derivative as recent.

\begin{proposition}[Successive ratios for the two derivatives at the last entrance]\label{prop:three-row-quotient}
In the dominant transfer through entrance $m\geq3$, one has
\bse
\bel{eq:three-row-completed}
 \Theta_j=(-1)^j\frac{\prod_{i=2}^{j+1}(ST)(l_i)}{\prod_{i=2}^j p_i}
 \qquad(1\leq j<m).
\ee
For the derivatives in~\eqref{eq:three-two-terminal-derivatives} one has
\bel{eq:three-row-terminal}
 Eg_m+c_{m-1}+\alpha_m g_m=-G_m\frac{\Theta_m}{\Theta_{m-1}},
 \qquad
 \delta\log\bigg|\frac{s_{m-1}}{s_{m-2}}\bigg|
 =\delta\log\bigg|\frac{\Theta_{m-1}}{p_m\Theta_{m-2}}\bigg| .
\ee
\ese
Both expressions can be computed from the differentiated fields at the first entrance and the values at the observed entrances, even if the last bounce is interrupted.
\end{proposition}
\begin{proof}
\noindent{\bf 1.} \emph{Division by the second component.}
By~\eqref{eq:three-row-commutator}, $R_k z^b$ is a linear combination of rows of indices at most $k-b$ and vanishes for $b>k$. Since $R_kU_j=0$ for $k<j$, for any scalar series $f$ we obtain
\be
 R_k(fU_j)=f(0)R_kU_j\quad(k\leq j),\qquad \mathscr D_j(0)=\prod_{i=2}^j G_i .
\ee
Take $f=1/\mathscr D_j$ and use~\eqref{eq:three-entrance-linear}. For $j<m$ the last factor $Eg_j+c_{j-1}+\alpha_jg_j$ equals $c_{j+1}$ by~\eqref{eq:three-backward-lists}. This gives~\eqref{eq:three-row-completed}. At $j=m$ we keep this factor and divide by $\Theta_{m-1}$, obtaining the first identity in~\eqref{eq:three-row-terminal}. For the second, the completed ratios give $G_{m-1}G_m=-p_m\Theta_{m-2}/\Theta_{m-1}$. We apply the product identity following~\eqref{eq:three-block-ratios}.

\vskip.2cm
\noindent{\bf 2.} \emph{The outer derivative.}
Write $\Psi^{(j)}_b=[z^b]\Psi^{(j)}$. We apply $\delta$ to $R_k(\Psi^{(j)},1)^{\mathsf T}=0$ for $0\leq k<j$. The coefficient of $\delta\Psi^{(j)}_k$ is $c_1\prod_{i=2}^{k+1}p_i$ by~\eqref{eq:three-row-commutator}. Thus these equations determine the derivatives in increasing order, with $\delta$ acting on the row coefficients in the order prescribed before~\eqref{eq:three-backward-lists}. The numerator and denominator of $\Psi^{(j)}$ have degrees at most $\lfloor j/2\rfloor$ and $\lfloor(j-1)/2\rfloor$. Hence $\mathscr D_j^2\delta\Psi^{(j)}$ has degree at most $j-1$, giving the last coefficient
\bel{eq:three-row-outer}
 \delta\Psi^{(j)}_j=-\sum_{b=0}^{j-1}
 \bigl([z^{j-b}](\mathscr D_j/\mathscr D_j(0))^2\bigr)\,\delta\Psi^{(j)}_b .
\ee
This computes $\delta\Theta_j$ without differentiating any later wall coefficient.
\end{proof}

\begin{lemma}[Uniform estimate near the diagonal for the derivatives of the last product]\label{lem:three-differentiated-rows}
Under the assumptions of~\autoref{prop:three-diagonal-sums} let $\delta=D^{-1/2}Y$ with $Y$ a direction of size at most $\ell^C$ in the fixed frame, or take the first variation normalized as in Step~{\bf 1} of~\autoref{cor:three-mean-extension}. For $1\leq j<m$ one has
\bel{eq:three-differentiated-rows}
 \delta\log|\Theta_j|
 =\frac{(-1)^j G_{j+1}}{\pi_j}
 \sum_{0\leq b\leq k\leq j}
 (M^{-1})_{jk}(\delta R_k)
 \bigl(z^b [z^b](\mathscr D_jU_j)\bigr).
\ee
Here $\delta$ acts only on the coefficients of the row. For $1\leq r<m$ the sum of the absolute contributions with $j-b\leq r$, including the prefactor, is at most $\ell^{Cr}$ uniformly in $m$. In particular this part costs at most $D^\epsilon$ with~\eqref{eq:three-diagonal-depth} after decreasing $c_\epsilon$.
\end{lemma}

\begin{proof}
\noindent{\bf 1.} \emph{Cancellation of the derivatives of the column.}
Put $W_j=\mathscr D_j\delta(U_j)_1-(U_j)_1\delta \mathscr D_j$. By the degree count in~\eqref{eq:three-row-outer}, $\deg W_j<j$. Differentiate $R_kU_j=0$ for $k<j$ and $R_j U_j=\mathscr D_j(0)\Theta_j$. More precisely, apply the same identities with the multiplier $\mathscr D_j$ held fixed during differentiation, and use $\mathscr D_j\delta U_j=W_j\mathbf v_0+(\delta \mathscr D_j)U_j$. For $k\leq j$ this gives
\be
 (\delta R_k)(\mathscr D_j U_j)+R_k(W_j\mathbf v_0)
 =\mathbf1_{\{k=j\}}\mathscr D_j(0)^2\delta\Theta_j .
\ee
Sum against $(M^{-1})_{jk}$. The second term gives $\pi_j[z^j]W_j=0$. Since $\mathscr D_j(0)^2\Theta_j=(-1)^j\pi_j/G_{j+1}$ by~\eqref{eq:three-row-completed}, this proves~\eqref{eq:three-differentiated-rows}.

\vskip.2cm
\noindent{\bf 2.} \emph{Dependence on the difference of indices.}
For either constant unit column $\mathbf v$, commute $z$ once by~\eqref{eq:three-row-commutator}. For $1\leq b\leq k<m$ one obtains
\bse
\be
 \frac{R_k(z^b\mathbf v)}{\pi_b}
 =\sum_{a=1}^{k-b+1}\frac{\gamma_{k,a}}{p_{b+1}}
       \frac{R_{k-a}(z^{b-1}\mathbf v)}{\pi_{b-1}} .
\ee
The multiplier for $a=1$ has modulus $|p_{k+1}/p_{b+1}|\leq1$. Each $a\geq2$ costs $\ell^{C(a-1)}$ and decreases $k-b$ by $a-1$. The sum of these decreases is at most $k-b$. Choosing the steps and their decreases costs at most $(2m)^{2(k-b)}$. The remaining row at $b=0$ costs at most $\ell^{C(k-b+1)}$ by Step~{\bf 1} of~\autoref{prop:three-diagonal-sums}. One outer derivative costs another polynomial in $\ell$ in this count. Indeed the same product rule with one marked factor gives $|\delta\gamma_{k,a}|\leq\ell^{C(a+1)}$ by the first entrance bounds. At most one multiplier with $a=1$ is differentiated and $|\delta\log|\pi_b||\leq\ell^C$. Thus
\be
 |M_{kb}|+|(M^{-1})_{kb}|\leq 2\ell^{C(k-b)},\qquad
 |(\delta R_k)(z^b\mathbf v)|\leq|\pi_b|\ell^{C(k-b+1)} .
\ee
\ese
For the inverse we used the finite triangular expansion, in which the strictly positive differences add to $k-b$.

\vskip.2cm
\noindent{\bf 3.} \emph{The two covering polynomials.}
In $[z^b](\mathscr D_jU_j)$ the two coverings together use $2j-1-2b$ single indices in the first component and $2j-2-2b$ in the second. A negative count gives zero. Once the single indices have been placed, the remaining pairs are determined. Thus this coefficient costs at most $\ell^{C(j-b)}$, since $m$ and the $|G_i|$ cost at most powers of $\ell$. The same bound holds for $|\pi_b/\pi_j|$ by the incoming speed estimate. Summing the resulting bounds over $j-b\leq r$ proves the assertion.
\end{proof}

Write $\mathcal R_{j,r}(\delta)$ for the right-hand side of~\eqref{eq:three-differentiated-rows} restricted to $j-b>r$. For $r$ as in the lemma, the second identity of~\eqref{eq:three-row-terminal} gives
\bse
\bel{eq:three-same-remainder}
 \delta\log\bigg|\frac{s_{m-1}}{s_{m-2}}\bigg|
 =\mathcal R_{m-1,r}(\delta)-\mathcal R_{m-2,r}(\delta)+\Obig(D^\epsilon).
\ee
Taking $\delta=\partial$ at the observation point and using the product formula after~\eqref{eq:three-block-ratios} yields
\bel{eq:three-same-remainder-E}
 Eg_m=-G_m\mathcal R_{m-1,r}(\partial)
       +\Obig(D^\epsilon).
\ee
\ese
Indeed $\partial\log|G_i|=(c_{i+1}-c_{i-1}-\alpha_i g_i)/G_i$ costs at most $\ell^C$ for $i<m$ by the free bounds. Thus $\partial\log|c_i|$ has the same bound, using $\partial\log|p_i|$. By~\eqref{eq:three-row-completed} this bounds $\partial\log|\Theta_j|$ by a power of $\ell$ for $j\leq m-2$. In particular $\mathcal R_{m-2,r}(\partial)$ is absorbed in the error. We use the lemma with a smaller exponent to absorb the powers of $\ell$. At $j=m-1$ the same argument would use $\partial c_m$, which is precisely the unknown derivative.

\paragraph{The lower orders in the Gevrey estimate.}
We apply the same calculation to the finite lists in~\autoref{prop:three-low-orders}. Here $J$ is the auxiliary order in that proposition, distinct from $\Kmax$. Let $\rho=D^{-1/2-\eta/2}$ and let $\mathcal N$ multiply each component by its total order, counting the variation once. We use the norm and the variation weight of that proposition. The ordered product rule makes $\mathcal N$ a derivation on these lists. In~\eqref{eq:three-differentiated-rows} take $\delta=\mathcal N$ and form the row and column
\bse
\bel{eq:three-order-input}
 \mathscr A_{jb}=\frac{(-1)^j}{\pi_j}
 \sum_{l=b}^j(M^{-1})_{jl}(\mathcal N R_l)z^b,\qquad
 \mathscr P_{jb}=G_{j+1}[z^b](\mathscr D_jU_j),\qquad 0\leq b<j<m .
\ee
Here the row acts on constant columns in $z$. In particular $\mathscr A_{jb}^{[0]}=0$. For $1\leq k<J$ and a sufficiently small fixed $\mu_\eta>0$ set
\bel{eq:three-order-tail}
 \mathscr H_j^{[k]}=
 \sum_{a=1}^k\ \sum_{\substack{0\leq b<j\\(j-b)\log\ell>\mu_\eta a\log D}}
       \mathscr A_{jb}^{[a]}\mathscr P_{jb}^{[k-a]} .
\ee
\ese
The row uses only the first entrance lists. The column is polynomial in the $G_i$ and uses at most $k-1$ outer differentiations.

\begin{corollary}[Reduction to a signed sum at each lower order]\label{cor:three-order-tails}
In the setting of~\autoref{prop:three-low-orders}, for $\beta>2$, $m\geq4$ and $1\leq k_0<J$, suppose the norms of $\lambda_h^{<k_0}$ at $\rho$ are at most one for $2\leq h\leq m$. Then
\bel{eq:three-order-tail-bound}
 \max_{4\leq h\leq m}
 \biggl\|\sum_{k=1}^{k_0}
 \biggl(\lambda_h^{[k]}-\frac1k\sum_{i=4}^h(-1)^{h-i}
       \bigl(\mathscr H_{i-2}^{[k]}-\mathscr H_{i-1}^{[k]}\bigr)\biggr)
 \biggr\|_\rho
 \lesssim D^{-\eta/4} .
\ee
Thus a uniform bound for the signed sums subtracted here, through $J-1$, suffices for the conclusions of~\autoref{prop:three-low-orders}, including the variation and the interrupted last passage.
\end{corollary}
\begin{proof}
\noindent{\bf 1.} \emph{The cost at the first entrance.}
The proof of~\autoref{lem:three-differentiated-rows} gives, with a fixed sufficiently large $A$ and $r_1=D^{-1/2}\ell^{-A}$,
\bse
\be
 \|\mathscr A_{jb}\|_{r_1}\leq\ell^{C(j-b+1)},\qquad
 \|\mathscr A_{jb}^{[a]}\|_\rho\leq
       \ell^{C(j-b+1)}(D^{-\eta/2}\ell^A)^a .
\ee
Indeed Step~{\bf 1} of~\autoref{cor:three-mean-extension} gives the lists with the additional inner derivatives. Each inner differentiation costs at most a power of $\ell$ after division by $\sqrt D$, since the orders used are at most $m+J+1$. We take $r_1$ below $r_0$ there by a sufficiently large power of $\ell$. Each ratio $p_{l+1}/p_{b+1}$ with $b\leq l<m$ then has norm at most $1+1/m$, by the pointwise inequality and the gain $r_1/r_0$ on positive total orders. Their product in a row costs at most $e$. The multiplier $\mathcal N$ costs at most $J$ and $\pi_b/\pi_j$ contains only $j-b$ inverse speeds. This proves the first inequality, and restriction gives the second. The bounds on $\lambda_h^{<k_0}$ and the exponential series give $\|G_i^{<k_0}\|_\rho\leq\ell^C$ by the bounds on $G_1,G_2,G_3$ at the first entrance. The count in Step~{\bf 3} of~\autoref{lem:three-differentiated-rows} yields
\be
 \|\mathscr P_{jb}^{<k_0}\|_\rho\leq\ell^{C(j-b+1)} .
\ee
\ese
For the omitted pairs $(a,b)$ the product therefore costs at most $D^{-\eta a/3}$ for $\mu_\eta$ sufficiently small and $D$ large. This estimate sums over all column orders below $k_0$.

\vskip.2cm
\noindent{\bf 2.} \emph{Summation over the entrances.}
The positive orders of $\log|p_i|$, $\log|G_2|$ and $\log|G_3|$ cost at most $D^{-\eta/2}\ell^C$ by the same restriction. By~\eqref{eq:three-row-completed}, for $4\leq i\leq m$,
\be
 \mathcal N(\lambda_i+\lambda_{i-1})
 =\mathcal N\log\bigg|\frac{p_i}{G_2G_3}\bigg|
  +\mathcal N\log|\Theta_{i-2}|-\mathcal N\log|\Theta_{i-1}| .
\ee
The last two terms are given by~\eqref{eq:three-order-input} before the restriction in~\eqref{eq:three-order-tail}. Sum with alternating signs, use $\lambda_3=0$ and divide each positive order by its index. All index counts cost only powers of $\ell$, giving~\eqref{eq:three-order-tail-bound}. If the signed sums have norm bounded by a fixed constant, reducing $\rho$ by a fixed factor makes their norm at most $1/2$ since all orders are positive. The estimates above hold also at this smaller radius. Induction from $k_0=1$ proves the required bound through $J-1$, as used in Step~{\bf 3} of~\autoref{prop:three-low-orders}. For $J=1$ there is no lower order to estimate.
\end{proof}

\begin{corollary}[The last row for mixed derivatives at entry]
\label{cor:three-last-mixed-row}
In the setting of~\autoref{cor:three-order-tails}, let $\beta>2$, $m\geq4$ and $1\leq k_0<J$. Suppose $\max_{2\leq h\leq m}\|\lambda_h^{<k_0}\|_\rho\leq1$. For the dominant transfer through entrance $m$, one has
\bse
\be\label{eq:three-mixed-earlier}
 \max_{2\leq h<m}\sum_{k=1}^{k_0}|\lambda_h^{[k]}|_{\rho,X_0}
 +\max_{1\leq j\leq m-2}\sum_{k=1}^{k_0}
       \frac1k|\mathscr H_j^{[k]}|_{\rho,X_0}
 \lesssim D^{-\eta/4},
\ee
\be\label{eq:three-mixed-terminal}
 \sum_{k=1}^{k_0}
 \Bigl|\lambda_m^{[k]}+\frac1k\mathscr H_{m-1}^{[k]}\Bigr|_{\rho,X_0}
 \lesssim D^{-\eta/4}.
\ee
\ese
These estimates include one variation whenever there is also a spatial derivative in the indicated direction.
\end{corollary}

\begin{proof}
\noindent{\bf 1.} \emph{The earlier entrances.}
We apply the identity for $E\log|g_h|$ in~\eqref{eq:three-observed-shift} for $2\leq h<m$. At orders through $k_0-1$, exponentiation of the $\lambda_i$ bounds $G_i$ and $1/G_i$ by powers of $\ell$, since the two factors of indices $2,3$ and their inverses have the bounds at $r_0$ used in~\autoref{lem:three-observed-orders}. The pointwise bounds follow from the free amplitudes, the active margins and the bounds on the normal speeds. The formula $c_i=p_i/G_i$ now bounds the orders of $c_{h+1}$ used on the right, also when $h=m-1$. Consequently $E\log|g_h|$ costs at most $\sqrt D\,\ell^C$ through total order $k_0-1$. The same estimate holds for $E\lambda_h$ by the normalization~\eqref{eq:three-parity-normalization}.

For an innermost derivative $X_0$ we gain a factor at most $\rho$ on increasing the spatial order by one. The error from $E-X_0$ has zero unvaried coefficient at the point. When a derivative falls on this difference, its positive orders cost at most $\ell^C\rho/r_0$, including its first variation. The remaining differentiated factor then has total order at most $k_0-1$. As in Step~{\bf 2} of~\autoref{lem:three-observed-orders}, moving the contracted index to the innermost position introduces at most $k-1$ commutators with the fixed fields. Each commutator lowers the order by one. Since $k_0$ and $m$ are bounded by powers of $\ell$, we obtain
\be\label{eq:three-mixed-interior}
 \max_{2\leq h<m}\sum_{k=1}^{k_0}|\lambda_h^{[k]}|_{\rho,X_0}
 \lesssim \ell^C\bigl(\rho\sqrt D+\rho/r_0\bigr)
 \lesssim D^{-\eta/2}\ell^C .
\ee
We have used no derivative of order $k_0$ at the last entrance.

\vskip.2cm
\noindent{\bf 2.} \emph{The completed rows.}
Taking logarithms of absolute values in~\eqref{eq:three-row-completed} and using $c_i=p_i/G_i$, we have
\bse
\be
 \log|\Theta_j|
 =\sum_{i=2}^{j+1}\bigl(\log|c_{i-1}|+\log|c_i|\bigr)
   -\sum_{i=2}^{j}\log|p_i|,\qquad 1\leq j<m .
\ee
For $j\leq m-2$ the largest index here is $m-1$. The positive orders of the initial factors and of $\log|p_i|$ cost at most $D^{-\eta/2}\ell^C$ by restriction from $r_0$. Hence~\eqref{eq:three-mixed-interior} gives the same bound, with a larger fixed exponent, for the contracted derivatives of $\log|\Theta_j|$. Moreover, for every $j<m$, the differentiated row formula~\eqref{eq:three-differentiated-rows} gives
\be\label{eq:three-mixed-truncation}
 \sum_{k=1}^{k_0}
 \Bigl\|(\log|\Theta_j|)^{[k]}-\frac1k\mathscr H_j^{[k]}\Bigr\|_\rho
 \lesssim D^{-\eta/3}\ell^C .
\ee
\ese
Indeed the omitted terms in~\eqref{eq:three-order-tail} have $a\geq1$ and $(j-b)\log\ell\leq\mu_\eta a\log D$. Step~{\bf 1} of~\autoref{cor:three-order-tails} bounds each by $D^{-\eta a/3}$, and the number of terms is polynomial in $\ell$. This proves~\eqref{eq:three-mixed-earlier}.

\vskip.2cm
\noindent{\bf 3.} \emph{The last entrance.}
At each positive total order the ratio of the two last completed rows gives
\be\label{eq:three-mixed-sign}
 \lambda_m^{[k]}+\lambda_{m-1}^{[k]}
 =\Bigl(\log\Bigl|\frac{p_m}{G_2G_3}\Bigr|
     +\log|\Theta_{m-2}|-\log|\Theta_{m-1}|\Bigr)^{[k]} .
\ee
The parity factors in~\eqref{eq:three-parity-normalization} occur once each. We contract one spatial index and use~\eqref{eq:three-mixed-interior} and~\eqref{eq:three-mixed-truncation}. Only the term with $\Theta_{m-1}$ remains, with the minus sign. This proves~\eqref{eq:three-mixed-terminal}.
\end{proof}

\begin{proposition}[The differentiated product with the velocities evaluated at the center]
\label{prop:three-speed-freezing}
For the dominant transfer~\eqref{eq:three-physical-step} on $m\geq4$ alternating entrances at walls $1,2$, take the hypotheses, radius $\rho$ and variation weight of~\autoref{cor:three-order-tails}, with $\beta>2$ and $1\leq k=k_0<J$. Write $H_i=(ST)(l_i)/4$ and let $E$ be the third field at the first entrance. With
\be\label{eq:three-speed-fixed}
 B_{hb}\coloneqq\sum_{i=h}^{b-1}(-1)^{i-h}u_i,\qquad
 M_k\coloneqq\max_{2\leq i\leq m}\|\lambda_i^{[k]}\|_\rho ,
\ee
one has, uniformly through the last observed entrance,
\be\label{eq:three-speed-frozen-shift}
 \max_{2\leq b\leq m}
 \Bigl\|2H_b^{[k]}+
     \sum_{h=2}^{b-1}B_{hb}(x_*)\bigl(E\log|H_h|\bigr)^{[k]}\Bigr\|_\rho
 \lesssim \ell^C\bigl(D^{-\eta/2}+D^{-1}(1+M_k)\bigr).
\ee
The point values of $B_{hb}$ in this formula are held fixed under variation.
\end{proposition}

\begin{proof}
\noindent{\bf 1.} \emph{The signed sum.}
Since $H_h=C_{h-1}C_h$ for $h\geq2$, we substitute the logarithmic identity~\eqref{eq:cheval-sum-logs} in the sum of the increments~\eqref{eq:three-product-error}. With $\alpha_i$ as in that formula we obtain
\be\label{eq:three-speed-before-freezing}
 2H_b=2H_1+\sum_{i<b}(Eu_i+\alpha_i u_i)
    -B_{1b}E\log|C_1|-\sum_{h=2}^{b-1}B_{hb}E\log|H_h| .
\ee
In the dominant transfer the same field $E$ occurs at every step. The signs in $B_{hb}$ result from solving successively for $\log|C_h|$, starting at $C_1$. We do not divide by $H_1$.

\vskip.2cm
\noindent{\bf 2.} \emph{The terms with a differentiated speed.}
At the radius $r_0=D^{-1/2}\ell^{-A}$ of~\autoref{cor:three-mean-extension}, the lists of $\sqrt D\,u_i$ and their inverses cost at most $\ell^C$. One spatial derivative on the shorter lists costs at most $\sqrt D\,\ell^C$. Restriction to $\rho$ gains $\rho/r_0$ on every positive total order, including a variation with no spatial derivative. Thus for $2\leq h<b\leq m$ we have
\bse
\be
 \|\sqrt D\,(B_{hb}-B_{hb}(x_*))^{\leq k}\|_\rho
       \lesssim D^{-\eta/2}\ell^C,\qquad
 \|(E\log|H_h|)^{<k}\|_\rho\lesssim\sqrt D\,\ell^C .
\ee
For the second bound we use $E\log|C_i|=E\log|u_i|-E\log|g_i|$ for $i=h-1,h$. The term with $i=1$ is known at the first entrance. At all other indices Step~{\bf 1} of~\autoref{cor:three-last-mixed-row} applies since $h+1\leq b$. This gives
\be
 \max_b\sum_{h=2}^{b-1}
 \bigl\|\bigl((B_{hb}-B_{hb}(x_*))E\log|H_h|\bigr)^{[k]}\bigr\|_\rho
 \lesssim D^{-\eta/2}\ell^C .
\ee
\ese
The number of indices is bounded by a power of $\ell$. The same restriction from $r_0$ bounds the order $k$ of $2H_1+\sum_{i<b}Eu_i-B_{1b}E\log|C_1|$ by $D^{-\eta/2}\ell^C$.

\vskip.2cm
\noindent{\bf 3.} \emph{The algebraic terms.}
The unindexed field $H$ in $\alpha_i$ is its initial field plus $2V\sum_{a<i,\,A_a=2}g_a$. Thus each term of $\alpha_i u_i$ involving any later $g_a$ contains the product $u_i g_a$. Since $\|\lambda_a^{<k}\|_\rho\leq1$, expansion of the normalized factors~\eqref{eq:three-parity-normalization} gives $\|G_a^{\leq k}\|_\rho\lesssim\ell^C(1+M_k)$ for $a\geq2$. Indeed an order $k$ factor can occur only once, multiplied by factors of order zero. We use $g_a=G_a/\sqrt D$ and the estimate for $\sqrt D\,u_i$. The terms involving only initial fields and speeds gain $\rho/r_0$ at positive orders. Thus
\be
 \sum_{i<b}\|(\alpha_i u_i)^{[k]}\|_\rho
 \lesssim \ell^C\bigl(D^{-(1+\eta)/2}+D^{-1}(1+M_k)\bigr).
\ee
Combining these bounds with~\eqref{eq:three-speed-before-freezing} proves~\eqref{eq:three-speed-frozen-shift}.
\end{proof}

The term containing $M_k$ can be absorbed in the estimate of the current order. Indeed $H_b$ is separated from zero by the active margins at the two successive entrances, for $b\geq2$. The positive orders below $k$ of $\log|H_b|$ have bounded norm by the parity normalization and the induction hypothesis. In the exponential series for $H_b/H_b(x_*)$ the part of order $k$ is $(\log|H_b|)^{[k]}$ plus a sum of products of lower orders of bounded norm. We use $\log|C_b|=\log|H_b|-\log|C_{b-1}|$ before estimating the sum. Since $\log|u_b|$ and the two normalizing factors have bounded positive orders, we obtain
\bse
\be
 M_k\lesssim\ell^C\Bigl(1+\max_{2\leq b\leq m}\|H_b^{[k]}\|_\rho\Bigr).
\ee
By~\eqref{eq:three-speed-frozen-shift} and $D^{-1}\ell^C=o(1)$ we deduce
\be\label{eq:three-only-shift}
 M_k\lesssim\ell^C\Bigl(1+\max_{2\leq b\leq m}
 \Bigl\|\sum_{h=2}^{b-1} B_{hb}(x_*)\bigl(E\log|H_h|\bigr)^{[k]}\Bigr\|_\rho\Bigr).
\ee
\ese
The estimate removes the derivatives of the velocity differences before summation in the Gevrey norm. The sum still uses one derivative beyond the current order. Applying~\eqref{eq:three-observed-shift} to its last term at this order would introduce $C_b^{[k]}$ again.

\subsection{Recovery of one order from the first entrance}
We now use the equation for the coefficient itself to estimate the sum in~\eqref{eq:three-only-shift}. The comparison in~\eqref{eq:three-two-terminal-derivatives} uses the first differentials at the preceding entrances. We can dispense with these and recover a whole order simultaneously at all the entrances. The same scalar differential operators apply to every order, every spatial direction and the first variation.

We use the notation of~\eqref{eq:three-entrance-operator}, writing $c_i=2C_i$, $p_i=2\sqrt D\,u_i$, $G_i=p_i/c_i$ and $\partial=D^{-1/2}E$. We denote the connection coefficient at entrance $i$ by $H(l_i)$ to distinguish it from the product $H_i$. For a field $f$ we use the finite list
\be\label{eq:three-inner-transfer}
 f[s]\coloneqq\sum_{a=0}^{m-1}\frac{s^a}{a!}\partial^a f .
\ee
We apply the outer derivatives to the whole list before evaluation at $x_*$. Thus a variation differentiates the coefficients of $E$ as well. In this calculation $s$ is a formal variable. We use $\partial_s$ for the shift in this list. The equations for $G_i$ in~\eqref{eq:three-backward-lists} give, for $1\leq i<m$,
\bse
\be\label{eq:three-inner-flow}
 \partial_s c_i=a_i(c_{i+1}-c_{i-1})+\mathcal F_i^{\rm alg},\qquad
 a_i\coloneqq-\frac{c_i^2}{p_i},\qquad
 \mathcal F_i^{\rm alg}\coloneqq\Bigl(\frac{\partial_s p_i}{p_i}+\frac{\alpha_i}{\sqrt D}\Bigr)c_i .
\ee
Here all entries are lists in $s$, and we use the equations through degree $m-i-1$. Indeed $\partial_s G_i=c_{i+1}-c_{i-1}-\alpha_iG_i/\sqrt D$. The algebraic factor is
\be\label{eq:three-inner-connection}
 \alpha_i=
 \begin{cases}
 H(l_i)+\vT_3,& A_i=1,\\
 -H(l_i)-VG_i/\sqrt D,& A_i=2,
 \end{cases}
 \qquad H(l_i)=H(l_1)+\frac{2V}{\sqrt D}
                   \sum_{a<i,\ A_a=2}G_a .
\ee
\ese
Only indices through $i$ occur in $\mathcal F_i^{\rm alg}$. In particular the coefficient multiplying $c_{i+1}$ in~\eqref{eq:three-inner-flow} is positive at the center. This formulation keeps the algebraic terms of the two reflections, as in the scalar reduction~\eqref{eq:three-scalar}.

\begin{proposition}[A common calculation for all derivatives of a given order]
\label{prop:three-inner-response}
For the dominant transfer in~\autoref{prop:three-speed-freezing}, let $1\leq k<J$ and assume the bounds of~\autoref{cor:three-order-tails} through order $k-1$. Use $\rho=D^{-1/2-\eta/2}$ and include the first variation with the same weight. Denote the unvaried value at $s=0$, $x=x_*$ by a star. Keep $c_0,p_i,H(l_1),\vT_3,V$ unchanged. In the algebra of outer derivatives through order $k$, prescribe
\bse
\be\label{eq:three-inner-data}
 c_1^\circ(0)=c_1(0),\qquad
 c_i^\circ(0)=\frac{p_i(0)}{G_{b(i)}(0)\,g_{i,*}^{\rm rel}}
                      \exp(-\lambda_i^{<k}),\qquad 2\leq i\leq m ,
\ee
where $b(i)$ selects $2$ or $3$ in~\eqref{eq:three-parity-normalization}. Take $c_m^\circ(s)$ constant in $s$ and compute $c_i^\circ$ by~\eqref{eq:three-inner-flow} in increasing powers of $s$. Define
\be\label{eq:three-inner-defect}
 f_k(s)\coloneqq\bigl(c_1[s]-c_1^\circ(s)\bigr)^{[k]} .
\ee
\ese
Then there are scalar differential operators $\mathcal P_i$ of order $i-1$, independent of $k$, such that
\be\label{eq:three-response-formula}
 \lambda_i^{[k]}=-\frac{(\mathcal P_i f_k)(0)}{c_{i,*}},\qquad
 \mathcal P_i=\sum_{a=0}^{i-1}\mathcal P_{ia}(s)\partial_s^a,\qquad
 \mathcal P_{i,i-1}(0)=\prod_{h<i}\frac{-p_{h,*}}{c_{h,*}^2}
 \quad (2\leq i\leq m).
\ee
For some fixed $B,C$, uniformly in the length and order, one has
\be\label{eq:three-response-cost}
 \sum_{a=0}^{m-1}\ell^{-Ba}\bigl\|[s^a]f_k\bigr\|_\rho\leq\ell^C,
 \qquad
 |\mathcal P_{ia}(0)|\leq \mathcal P_{i,i-1}(0)\,\ell^{C(i-1-a)} .
\ee
For $k=1$ the first bound improves to $D^{-\eta/2}\ell^C$.
\end{proposition}

The required input at order $k$ consists of first entrance data. In particular neither an order $k$ derivative at another entrance nor a derivative of the last outgoing coefficient is needed. The number of derivatives on the first entrance data can reach $k+m-1$.

\begin{proof}
\noindent{\bf 1.} \emph{Comparison on the finite lists.}
We need the list with index $i$ only through degree $m-i$. At $s=0$ the two lists agree below outer order $k$ by~\eqref{eq:three-inner-data}. The identity $G_i=G_{b(i)}g_{i,*}^{\rm rel}\exp(\lambda_i)$ gives
\be\label{eq:three-inner-initial-gap}
 \bigl(c_i(0)-c_i^\circ(0)\bigr)^{[k]}=-c_{i,*}\lambda_i^{[k]} .
\ee
In particular there is no difference for $i=2,3$. For $a\geq1$ and $i+a\leq m$, the coefficient of degree $a$ uses only indices $j\leq i+1$ through degree $a-1$. Hence the agreement below outer order $k$ persists through degree $m-i$. The last prescribed constant does not affect the calculation beyond its value at zero.

Put $U_i=(c_i-c_i^\circ)^{[k]}$ and $U_0=0$. Let $L_{ij}$ be the derivative in $c_j$ of the right side of~\eqref{eq:three-inner-flow} at the common unvaried lists, for $j\leq i$. We differentiate the whole expression, including the sum in~\eqref{eq:three-inner-connection}. At outer order $k$ a difference can occur only once. The other factors then have outer order zero. We obtain
\bse
\be\label{eq:three-response-linear}
 \partial_s U_i=a_i U_{i+1}+\sum_{j=1}^i L_{ij}U_j
              \pmod {s^{m-i}},\qquad U_1=f_k .
\ee
Here and below the coefficients of the linear system use outer order zero. Starting with $\mathcal P_1=\mathrm{Id}$, we set
\be\label{eq:three-response-recursion}
 \mathcal P_{i+1}=a_i^{-1}\Bigl(\partial_s\circ \mathcal P_i-\sum_{j=1}^i L_{ij}\mathcal P_j\Bigr) .
\ee
\ese
Since $U_i=\mathcal P_i f_k$ through degree $m-i$, the initial difference~\eqref{eq:three-inner-initial-gap} gives~\eqref{eq:three-response-formula}. The coefficient of the highest derivative is multiplied by $a_i^{-1}$ at each step. The argument applies componentwise to ordered outer derivatives. No commutation with $E$ is used.

\vskip.2cm
\noindent{\bf 2.} \emph{A uniform bound before inversion.}
Use the sum of the coefficient norms with weight $\sigma^a$ in degree $a$, $\sigma=\ell^{-B}$. At $s=0$, all the lists in~\eqref{eq:three-inner-data} and their inverses cost at most $\ell^C$. This follows from the induction bound, the active margins and the estimates for the factors of indices $2,3$ in Step~{\bf 2} of~\autoref{cor:three-mean-extension}. Only the active coefficients are inverted. For the prescribed first entrance fields and $p_i$ the same bound holds in the inner variable, including $\partial_s p_i$ and $1/p_i$. Indeed a shift $D^{-1/2}E$ costs at most $\ell^C$ on shortening the original lists at $r_0$, since the orders used are polynomial in $\ell$. Taking $B$ large sums the resulting geometric bound. For the variation we differentiate also the field in each shift. The prescribed positive outer orders gain $\rho/r_0$ by restriction.

To bound the comparison lists, suppose their positive inner degrees through $a$ cost at most $\ell^{-C_1}$ for every index, with $C_1$ larger than the fixed exponent for the inverses at zero. The geometric series bounds the inverses through degree $a$. The right side of~\eqref{eq:three-inner-flow} now costs at most $\ell^{C_2}$ through that degree since $m\leq\ell^C$. Integration costs at most $\sigma$. Choosing $B>C_1+C_2+1$ proves the induction. At $k=1$ the outer differential of the initial lists costs at most $D^{-\eta/2}\ell^C$ since $\lambda_i^{<1}=0$. The same proof applies with the additional weight $D^{\eta/2}$ on this differential, which occurs only once. This proves the first bound of~\eqref{eq:three-response-cost}.

\vskip.2cm
\noindent{\bf 3.} \emph{The coefficients of the differential operators.}
Let $W_i=\prod_{h<i}a_h^{-1}$ at outer order zero. In the equation for $\mathcal P_{i+1}/W_{i+1}$ the leading operation is $\partial_s\circ(\mathcal P_i/W_i)$. The other multipliers are $W_i'/W_i$ and $-L_{ij}W_j/W_i$. The former is a sum of $i-1$ logarithmic derivatives. The latter uses just $i-j$ factors $a_h$ in the quotient. By Step~{\bf 2} their norms cost at most $\ell^C$ and $\ell^{C(i+1-j)}$, respectively, using only the degrees needed. Differentiating a multiplier costs at most $m/\sigma$ while shortening its list.

In expanding the recursion, an undifferentiated passage from $\mathcal P_i/W_i$ to the next operator with the derivative acting on the argument increases its order by one and costs one. A derivative on a coefficient or use of $W_i'/W_i$ loses one order. A term with $L_{ij}$ loses $i+1-j$ orders. For the coefficient of $\partial_s^a$ in $\mathcal P_i/W_i$ the losses add to $i-1-a$. There are at most $(4m^2)^{i-1-a}$ choices, by specifying the positions, types and lengths of the losses. This proves the second bound of~\eqref{eq:three-response-cost}.
\end{proof}

\begin{proposition}[Sensitivity to one incoming derivative in the scalar transfer]
\label{prop:three-scalar-sensitivity}
Let $\beta>2$, $\ell={\log D}$ and let $4\leq m\leq\ell^{\beta/2}$ be an integer with $m\log\ell/\log D\to\infty$. This includes $m=\lfloor\ell^\gamma\rfloor$ for $1<\gamma<\beta/2$. In one scaled coordinate $x$ put $D^{-1/2}E=\partial_x$ and $\rho=D^{-1/2-\eta/2}$ as in~\autoref{prop:three-speed-freezing}. For any fixed $K>0$ and all sufficiently large $D$ there are two sets of analytic incoming coefficients for the scalar recurrence
\be\label{eq:three-response-model}
 c_{i+1}=c_{i-1}+\partial_x(p_i/c_i),\qquad 1\leq i<m ,
\ee
with the same speeds, $2\leq |p_i(0)|\leq4$, $c_0=1$ and $c_i(0)=1$ for every $i\leq m$. The incoming functions $c_1$ are uniformly bounded on a fixed complex disk in $x$ and their difference there is smaller than every inverse power of $D$. At $i<m$ their outputs agree through derivative order $m-i$ at zero. Nevertheless at $k=1$ the difference of the signed sums in~\eqref{eq:three-only-shift}, with the radius weight included, has modulus
\be\label{eq:three-response-test}
 \rho\biggl|\Delta\sum_{h=2}^{m-1}B_{hm}(0)\,E\bigl(E\log|H_h|\bigr)(0)\biggr|
 =\frac12 D^{K-\eta/2}.
\ee
Here $\Delta$ is the difference of the two evaluations, $C_h=c_h/2$ and $H_h=c_{h-1}c_h/4$. Only the summand $h=m-1$ changes. The same difference for $\rho E\log|C_m|$ has modulus $D^{K-\eta/2}$.
\end{proposition}
This calculation concerns a restart on a disk of radius proportional to $D^{-1/2}$ in the original coordinate. It explains the importance of the length in~\eqref{eq:three-mixed-length}. It gives no counterexample for the Einstein equations with the prescribed data at the initial radius.

\begin{proof}
\noindent{\bf 1.} \emph{The normal speeds.}
We fix a small $\omega>0$. At an initial wall $1$ we use the null velocity
\bse
\be
 \sqrt D\,\vb=(ab,a^2-ab,b^2-ab),\qquad
 a=\frac{1+\omega x}{\sqrt m},\qquad b=-\sqrt m(1-\omega x).
\ee
We have $G(E\vb,E\vb)(0)=8\omega^2$. Since $u_1=2\vb^1$ and $u_{i+1}-u_i=\vb^1+\vb^2$ at the first entrance, the reflected speeds satisfy
\be\label{eq:three-response-speeds}
 p_i=2\sqrt D\,u_i=-4(1-\omega^2x^2)+2\tau_i(1+\omega x)^2,
 \qquad \tau_i\coloneqq(i-1)/m .
\ee
\ese
In particular $-\partial_x^2p_i(0)/p_i(0)=2\omega^2(2+\tau_i)/(2-\tau_i)$. Thus the second derivatives have the opposite sign to the speeds and the quotient increases along the sequence.

\vskip.2cm
\noindent{\bf 2.} \emph{A bounded reference sequence.}
We prescribe $c_0=c_m=1$ and $c_i(0)=1$ for $1\leq i<m$. We solve
\be
 \partial_x c_i=\frac{\partial_x p_i}{p_i}c_i
            -\frac{c_i^2}{p_i}(c_{i+1}-c_{i-1}),\qquad 1\leq i<m .
\ee
On a fixed disk the speeds have modulus at least one. On $\max_i|c_i-1|\leq1/2$ the right side is bounded and Lipschitz in the maximum norm with constants independent of $m$, since each equation uses only three indices. Integration from zero is therefore a contraction on the corresponding ball of holomorphic functions on a smaller fixed disk. The resulting solution satisfies~\eqref{eq:three-response-model}.

\vskip.2cm
\noindent{\bf 3.} \emph{Changing only the derivative of order $m$.}
We keep $c_0$ and replace $c_1$ by $c_1+\epsilon_m x^m$. We define the new germs by forward iteration of~\eqref{eq:three-response-model}. At each step the denominator at zero remains one. For $1\leq i\leq m$ we obtain
\bse
\be\label{eq:three-response-leading}
 \Delta c_i=\epsilon_m\frac{m!}{(m-i+1)!}
    \prod_{h<i}(-p_h(0))\,x^{m-i+1}+\Obig(x^{m-i+2}).
\ee
Indeed $\Delta(p_i/c_i)=-p_i\Delta c_i/(c_i(c_i+\Delta c_i))$ and the difference at $i-1$ has two more powers than the leading difference at $i+1$. We choose
\be
 \epsilon_m\coloneqq\frac{D^K}{m!\prod_{h<m}(-p_h(0))}.
\ee
\ese
Since $\log m\geq\log\log D-\log\log\ell$ for all large $D$, the length assumption implies $m\log m/\log D\to\infty$. On a fixed disk of radius $0<r_*<1$ inside the disk of Step~{\bf 2}, the logarithm of the norm of the incoming perturbation is $K\log D-m\log m+O(m)$. It is smaller than $-N\log D$ for every fixed $N$ at large $D$. More precisely, the same computation for $m\sim a\log D/\log\ell$ with fixed $a>0$ gives a perturbation of size $D^{K-a+o(1)}$.

At the last entrance~\eqref{eq:three-response-leading} gives $\Delta\partial_x c_m(0)=D^K$. At the preceding entrance it gives $\Delta\partial_x^2\log|H_{m-1}|(0)=D^K/(-p_{m-1}(0))$. For $h\leq m-2$ both factors of $H_h$ agree through order two. Thus the entire difference in~\eqref{eq:three-response-test} comes from $B_{m-1,m}(0)=p_{m-1}(0)/(2\sqrt D)$. Multiplication by $\rho D$ gives the stated value. In particular $|\Delta E C_m(0)|=D^{K+1/2}/2$. For $K>5/6$ this exceeds the scale of~\eqref{eq:three-pair-all} even at order zero of the differentiated sum in this scalar model.

\vskip.2cm
\noindent{\bf 4.} \emph{The two transverse derivatives and the variation.}
The same construction applies to a transverse derivative. We introduce a second scaled variable $z$, keep the speeds independent of $z$ and change $c_1$ by $m\epsilon_m z x^{m-1}$ instead. At $z=0$ the two solutions now agree as functions of $x$ at every entrance. We differentiate the recurrence once in $z$ at zero. The same induction as in~\eqref{eq:three-response-leading} gives $\Delta\partial_z c_m(0,0)=D^K$, with zero differences of $\partial_z c_i(0,0)$ for $i<m$. Either transverse coordinate can be used. Taking $z$ as a variation parameter gives the identical calculation for the unweighted first variation. In particular even knowledge of all the unvaried derivatives along $E$ in this scalar problem would not determine the transverse estimate.
\end{proof}

\par

\paragraph{The time at which to differentiate the product.}
We return to the actual solution, with the original numbering of the entrances and $G_i=\log|C_i|$ as in~\autoref{prop:three-entry-directions}. Consider two successive indices $a<h$ in the list without wall $3$. At a change of wall we take
\bel{eq:three-product-trace}
 P_h^{\rm tr}=
 \begin{cases}
 (ST)(l_h)/4,& A_a=1,\quad A_h=2,\\
 (ST)(r_a)/4,& A_a=2,\quad A_h=1 .
 \end{cases}
\ee
The second choice precedes a possible intervening reflection at wall $3$. This removes the derivative of $W$ from the comparison of the two factors. At a repeated wall $2$, the change of $S$ across wall $3$ must instead be included.

For $A_i=1,2$ and $p\in \mathscr I_i$ of~\autoref{prop:three-entry-directions}, let $b$ be the last \emph{strictly earlier} index of the shortened list with $A_b\ne p$. If there is none, take $b$ to be the first index of that list. With $Y=Y_{p,i}$ we set
\bse
\bel{eq:three-product-direction}
 \mathscr Z_{i,p}=
 \sum_{\substack{b<h\leq i\\h\in\mathcal J}}
       \sigma_h Y\log|P_h^{\rm tr}|
 -\mathbf1_{\{p\ne3\}}
 \sum_{\substack{b<h\leq i\\(A_a,A_j,A_h)=(2,3,2)}}
       \frac{\sigma_h f_j}{2C_h}\,Y W(l_a) .
\ee
In the second sum $a$ precedes $h$ in the shortened list and $j$ is the intervening index. For a last unfinished passage at wall $3$ and $p=1,2$ we put
\bel{eq:three-product-last-three}
 \mathscr Z_{i,p}=\frac1{2C_i}
       \sum_{\substack{a<i\\A_a=2}} f_a Y_{p,i} W(l_a).
\ee
\ese
Every field in these sums acts with its coefficients at $l_i$. The norm is taken after summation on the ball at $l_i$.

\begin{proposition}[Products at changes of wall and transverse derivatives of shear]
\label{prop:three-product-directions}
For the vacuum solution and the provisional estimates of~\autoref{prop:three-entry-directions}, the weighted estimate~\eqref{eq:three-weighted-first-only} holds if and only if, uniformly on the observed prefixes, one has
\bel{eq:three-entry-short-test}
 \sum_{l_i\leq t}\mathfrak m_i\sum_{p\in \mathscr I_i}
       \|\mathscr Z_{i,p}\|_{z_i}=o_L(1).
\ee
For each direction the first sum in~\eqref{eq:three-product-direction} contains at most two products. At a completed passage it contains at most one. For $p=3$ only the last change can contribute, and only if it occurs at $i$.
\end{proposition}

\begin{proof}
\noindent{\bf 1.} \emph{The two traces.}
Only reflected passages precede a later entrance in the list. There is at most one intervening wall $3$, as in~\autoref{prop:three-switch-test}. Consecutive times in the list satisfy $\ell_a\asymp\ell_h$. Indeed, at the center a reflection and its inverse have bounded Euclidean norms and the free errors decrease rapidly. Thus $\mathfrak b$ at consecutive entrances is comparable by causality, the timelike character of $\barrew$ and the lower bound~\eqref{eq:three-log-speed}. We use $\ell_a\asymp1+\log(1/\mathfrak b_a)$ from~\autoref{lem:three-speed-tail}.

By the transfer~\eqref{eq:upper-transfer} in the components of~\eqref{eq:three-transfer-table}, $T$ is unchanged at $1$ and $3$, and $S$ is unchanged at $2$, up to rapidly decreasing errors. Thus when $A_a=1$ the value of $T$ is carried to $l_h$. When $A_a=2$ the value of $T$ at $r_a$ is carried to $l_h$, whereas $S$ at $r_a$ still equals $2C_a$ up to the same errors. In both cases we obtain
\bel{eq:three-product-trace-log}
 \sigma_h G_h-\sigma_a G_a
    =\sigma_h\log|P_h^{\rm tr}|+\mathcal R_h .
\ee
Here and below $\mathcal R_h$ denotes an error whose first derivative also decreases rapidly in the norm at $z_h$. Indeed, both factors at the selected trace have inverses bounded by $C\ell_h$ in this norm by the two active margins and the small positive orders. For the errors we first take the norm at insertion and then restrict. This justifies taking the logarithm and one derivative. A pair $1,3,1$ cannot occur since reflection at $3$ leaves the outgoing normal velocity of wall $1$ unchanged up to the free errors.

\vskip.2cm
\noindent{\bf 2.} \emph{The return to wall $2$.}
For $2,3,2$ the same table gives $2C_h=2C_a-f_jW(l_a)+\mathcal R_h$ since $W$ is unchanged at $2$. Before estimating either logarithm we take their difference. We obtain
\bse
\bel{eq:three-product-return}
 Y(G_h-G_a)=
 -\frac{f_j}{2C_h}\,Y W(l_a)
 +\frac{W(l_a)}{2C_h}\bigl(f_j YG_a-Yf_j\bigr)+Y\mathcal R_h .
\ee
We have renamed the error after division. The second term costs at most
\be
 C\ell_h^C\bigl(1+U_a N_a+U_jN_j\bigr),\qquad
 N_a=\|\ehat G_a\|_{z_a}.
\ee
\ese
Indeed $U_j\lesssim\widetilde t_a^{-1/2}\lesssim\ell_a^C U_a$, and the quotient rule gives $\|\ehat f_j\|_{z_j}\lesssim\ell_j^C(1+U_j N_j)$. The free bound on $W$ and the positive orders in~\eqref{eq:velocity-shifts} give $\|W(l_a)\|_{z_a}\lesssim\ell_a^C$. Each index occurs at most twice in these bounds for a fixed observation. Hence~\eqref{eq:three-entry-mass-tail} and~\eqref{eq:three-entry-absorb} bound the weighted sum of the errors, including the second term, by $o_L(1)(1+\mathcal A_{\rm ent}(t))$.

For $p=3$ we have $h=i$ if there is any term. To avoid a derivative of $W$ in the rotated direction, use $E_a$ in the entire identity~\eqref{eq:three-product-return}. The cost of returning to $E_i$ on the left is bounded by
\begin{equation*}
 C\ell_i^C\widetilde t_a^{-1/2}(N_a+N_i)
\end{equation*}
by the algebraic change of the third field at wall $3$. For the term with $N_i$, we use $\widetilde t_a^{-1/2}\ell_i^C=o_L(1)$ uniformly. For the term with $N_a$ we use~\eqref{eq:three-entry-absorb}. Finally the first constraint in~\eqref{eq:three-entry-two-constraints} bounds $U_j\|E_a W(l_a)\|_{z_a}$ by $C\ell_a^C(1+\sum_{v\leq a} U_v N_v)$. This proves that the entire difference at a repeated wall is negligible in the weighted estimate for $p=3$.

\vskip.2cm
\noindent{\bf 3.} \emph{The starting index and the last entrance.}
If $A_b\ne p$ and $b<i$, the derivative $Y_{p,b}G_b$ costs at most $C\sqrt{\widetilde t_b}\ell_b^C$ by~\eqref{eq:three-completed-direction}. The coefficients of $Y_{p,i}-Y_{p,b}$ in the reference frame cost at most $C\ell_b\mathfrak b_b$ in the norm at $z_i$, by the algebraic frame transfer and~\eqref{eq:three-causal-tail}. This is bounded by $C\ell_b^C U_b$. If no such $b$ exists, the first entrance of the shortened list is preceded by at most one visit to wall $3$. The initial Gevrey bounds and the algebraic transfer of $S,T$ at $3$ give $\|Y_{p,i}G_b\|_{z_i}\lesssim\ell_b^C$. These initial terms are covered by~\eqref{eq:three-entry-mass-tail} and~\eqref{eq:three-entry-absorb}. In particular the case $b=i$ needs no estimate at a subsequent entrance.

For $A_i=1,2$, we sum the derivatives of~\eqref{eq:three-product-trace-log} and the signed differences in~\eqref{eq:three-product-return} with the same field $Y_{p,i}$ throughout. All indices strictly between $b$ and $i$ in the shortened list have label $p$. This proves the claimed count of products. For $A_i=3$ unfinished, we differentiate the identity
\begin{equation*}
 2C_i=\vS_2{}^3(t_0)+\sum_{\substack{a<i\\ A_a=2}}f_a W(l_a)
       +\sum_{a<i}\mathcal R_a+\mathcal R_{\rm in},
\end{equation*}
where the last error includes the initial free flight. Only the terms in~\eqref{eq:three-product-last-three} remain after the same estimate of the differentiated $f_a$. The initial term and the summed errors have bounded first derivatives. Since $C_i$ is bounded away from zero by~\autoref{lem:three-protected-quadratic}, we have thus proved, with $\sigma_i=1$ also at wall $3$ for this formula,
\bel{eq:three-product-comparison}
 \sum_i\mathfrak m_i\sum_{p\in \mathscr I_i}
    \|\sigma_iY_{p,i}G_i-\mathscr Z_{i,p}\|_{z_i}
 \leq o_L(1)\bigl(1+\mathcal A_{\rm ent}(t)\bigr).
\ee
The two inequalities at the end of the proof of~\autoref{prop:three-entry-directions} and absorption give the conclusion.
\end{proof}
\par

\paragraph{The transverse derivative of $W$ between visits to wall $3$.}
We can restrict both sums involving $YW$ to the intervening alternation. For a visit $j$ to wall $3$, let $d(j)$ be the preceding visit to that wall, or zero in its absence. In~\eqref{eq:three-product-last-three} it suffices to sum over $d(i)<a<i$. In~\eqref{eq:three-product-direction}, at each return $2,3,2$ with indices $a,j,h$, one may make the replacement
\bel{eq:three-return-local}
 f_j YW(l_a)\quad\longmapsto\quad
 -\frac{f_j}{f_a}\sum_{\substack{d(j)<v<a\\A_v=2}} f_v YW(l_v),
 \qquad Y=Y_{p,i},\quad p=1,2 .
\ee
The equivalence in~\autoref{prop:three-product-directions} is unchanged. In particular there is no contribution from this return when $a$ is the only visit to wall $2$ since the preceding wall $3$.

Indeed, write $C_{3}(v)=\vS_2{}^3(v)/2$ for the coefficient of wall $3$ at time $v$. Between $l_{d(j)}$ and $l_j$, starting at $t_0$ when $d(j)=0$, the transfer table~\eqref{eq:three-transfer-table} gives, with $d=d(j)$,
\bse
\bel{eq:three-return-sum}
 \sum_{\substack{d<v<j\\ A_v=2}} f_v YW(l_v)
  =2Y\bigl(C_3(l_j)-C_3(l_d)\bigr)
   -\sum_{\substack{d<v<j\\ A_v=2}} W(l_v)Y f_v+\mathcal R .
\ee
Here $l_0=t_0$, and the errors have bounded sum in the norm at $z_i$ for $i\geq j$. For $d>0$ the passage at $d$ is completed. Thus $Y_{p,d}C_3(l_d)$ costs at most $C\sqrt{\widetilde t_d}\ell_d^C$ by~\eqref{eq:three-completed-direction}. Replacing $Y_{p,d}$ by $Y$ costs at most $C\ell_d^C U_d N_d$ by the frame estimate in Step~{\bf 3} above. For $d=0$ we use the fixed initial bound. This proves the restriction of~\eqref{eq:three-product-last-three} by differentiating $C_3(l_i)$ from $l_d$.

For a return $2,3,2$, passage $j$ is completed as well. Applying the same argument at both ends of~\eqref{eq:three-return-sum} gives
\bel{eq:three-return-bound}
 \Bigl\|\sum_{\substack{d<v<j\\A_v=2}} f_v YW(l_v)\Bigr\|_{z_i}
 \lesssim \ell_i^C\Bigl(\sqrt{\widetilde t_i}+\sum_{v\leq i}U_v N_v\Bigr).
\ee
\ese
The norm of $f_j/f_a$ is at most $C\ell_i^C$ by~\eqref{eq:three-log-speed}, the free amplitudes and the geometric series for $1/u_a$ at $z_a$. Isolating the last term $v=a$ proves~\eqref{eq:three-return-local} since the logarithmic count and~\eqref{eq:three-entry-mass-tail}--\eqref{eq:three-entry-absorb} make the total error $o_L(1)(1+\mathcal A_{\rm ent}(t))$. This argument uses no lower bound for a sum of the signed $f_v$.
\par

\begin{proposition}[Derivatives on a longer sequence of observed entrances]\label{prop:three-through-three}
In dimension $3$, consider the solution on a provisional interval of~\autoref{subsec:three-quadratic} with logarithmic thickness, $\beta>0$, and the full free bounds~\eqref{eq:three-zero-target}. Fix $i\leq j$ and take the bounds of~\autoref{lem:three-last-extension} on $\log|C_h|$ for $h<i$ and, for the varied estimate, on $C_h'/C_h$ for $h<i$. Put $D=\widetilde t_j$, $\ell=\ell_j$, $M=j-i+1$. For $0<\tau<1/64$ there is a constant $c_\tau>0$ such that, if
\bse
\bel{eq:three-mixed-length}
 M\log\ell\leq c_\tau\log D,\qquad
 r=D^{-1/2-\tau},\qquad N=\big\lceil\ell^{2+\beta/2}\big\rceil ,
\ee
then for $D$ sufficiently large, $i\leq h\leq j$ and $g=C_h$ or $g=\log|C_h|$, one has at $x_*$
\bel{eq:three-mixed-result}
 \sum_{k=1}^N\frac{r^k}{k!}|\ehat^k g|
 +\frac{r\sqrt D}{C_L\varepsilon D^\Gamma}
   \sum_{k=0}^N\frac{r^k}{k!}|\ehat^k g'|
 \leq D^{-\tau/2}
\ee
\ese
for a fixed $\Gamma$. One omits the second sum in the reference estimate. In particular one has the reference bound in~\eqref{eq:three-point-list} with $\gamma_2=1$. With the varied bounds on the earlier entrances one also has the second bound there with $\gamma_1$ sufficiently large. One may stop at $l_j$, irrespective of the next wall or of the existence of an exit at $j$.
\end{proposition}

\begin{proof}
\noindent{\bf 1.} \emph{The fields known before the first transfer.}
We take all the derivatives at fixed times. We include the variation by adjoining a variable $\xi$ with $\xi^2=0$ and replacing $g$ by $g+\xi g'/(C_L\varepsilon D^\Gamma)$. The constants in the normalization are fixed as in Step~{\bf 1} of~\autoref{lem:three-last-extension}. We use the sum of absolute values over ordered derivatives. All lists below are finite.

At consecutive entrances the size of the velocity at the center changes by at most a fixed factor in either direction, as in Step~{\bf 1} of~\autoref{prop:three-product-directions}. In particular the velocity bounds~\eqref{eq:three-radius-speed} at the two ends give
\bse
\bel{eq:three-mixed-times}
 D/\widetilde t_i\lesssim C^M\ell^{2\beta}=D^{o(1)} .
\ee
{Here and below the factor $C^M$ has a fixed base. The last equality follows from~\eqref{eq:three-mixed-length}. Put $Q=N+20(M+1)$. Step~{\bf 1} of~\autoref{lem:three-last-extension} applies before the transfer at $i$, independently of the length to be treated. For $F=(\vS,\vT,P,P^{-1})$, $i\leq h\leq j$ and $0\leq k\leq 2Q$ we obtain, coefficientwise in $\xi$,}
\bel{eq:three-mixed-input}
 |\ehat^k F(l_i)|\leq \ell^{C(k+1)}\widetilde t_i^{k/2},\qquad
 |\ehat^k u_h|\leq \ell^{C(k+1)}\widetilde t_h^{(k-1)/2}.
\ee
\ese
Indeed the inverse radii there cost at most $\ell^C\sqrt{\widetilde t_h}$ and $(k!)^{s_*}\leq\ell^{Ck}$ in this range. We use $1+j\lesssim\ell^{1+\beta/2}$ here. The bounds on the coefficients at the center give $|C_h|\lesssim\ell^C$ and $|C_h|^{-1}\lesssim\ell$ for the active wall.

We use~\eqref{eq:upper-transfer} at the completed passages $i,\ldots,j-1$, with $f_h=-u_h/C_h$. The errors of the reflection and of the free flight are smaller than every inverse power of $D$ through $2Q$ orders, also after normalization of the variation. Indeed we apply the first two steps of the proof of~\autoref{lem:st-log-actual} separately to each passage, keeping the change of the third vector at wall $3$. The active coefficient at that wall has zero principal change by~\eqref{Sdom}. At a common radius $D^{-P_0}$, $P_0$ sufficiently large, the active margin and~\eqref{eq:three-log-speed} allow the two divisions in that proof. Returning to unweighted derivatives costs at most $\exp(C_LQ\log D)$, in addition to the variation cost $\exp(C_LD^{2\delta}\ell)$. Both are absorbed by the decay at the first switching level by~\eqref{eq:three-mixed-times} and $2\delta<1/6$. The orders used here are below the old cutoff. We need no estimate on a sum of errors propagated through an inverse of a future coefficient.

\vskip.2cm
\noindent{\bf 2.} \emph{The equation for the successive active coefficients.}
We remove the visits to wall $3$ from the list of indices, keeping their effects in the equations. We group consecutive occurrences of the same wall in the remaining list. Let $h_a$ be the first index of group $a$, $1\leq a\leq n$. A group and the adjacent visits to wall $3$ contain only a bounded number of indices. Indeed the interchanges at $2,3$ remove an inversion of the three velocity components, and a reflection at $3$ preserves the velocity paired with $w_1$. The incoming margin~\eqref{eq:three-log-speed} dominates the free errors. Thus there are at most three consecutive interchanges and $1,3,1$ cannot occur. For $h$ in group $a$ we have $\widetilde t_h/\widetilde t_{h_a}\lesssim\ell^C$ by the same comparison as in~\eqref{eq:three-mixed-times}.

We write $E=\ve_3(l_i)$, including its variation. We set $\mu_a=\sqrt{\widetilde t_{h_a}}$, $c_a=2C_{h_a}$ and let $c_0$ be the other one of $S,T$ at $l_i$. Thus $c_0$ need not be separated from zero. For $a<n$ we introduce
\bse
\bel{eq:three-mixed-speed}
 p_a=2\mu_a\sum_{h\text{ in group }a}u_h,\qquad
 |p_a(x_*)|^{-1}\lesssim\ell^C .
\ee
The lower bound follows from the first incoming speed since every summand is negative. With the errors specified below we have
\bel{eq:three-mixed-transfer}
 c_{a+1}-c_{a-1}=\mu_a^{-1}E(p_a/c_a)+\mathcal R_a,\qquad 1\leq a<n .
\ee
\ese
In fact the derivative at $h$ in~\eqref{eq:log-transfer-one} or~\eqref{eq:log-transfer-two} is $E_h(2u_h/(2C_h))$, where $E_h=\ve_3(l_h)$. The active coefficient is carried unchanged at its own wall, up to the discarded errors. At wall $3$ the principal changes of $S,T,E_h$ are $-f_hW(l_h),0,f_h\ve_2(l_h)$, respectively. Thus $\mathcal R_a$ contains the algebraic changes of the passive coefficient since it was last active, the discarded errors and, for $h$ in group $a$, the terms
\be
 (E_h-E)(u_h/C_h)+E\bigl(u_h/C_h-2u_h/c_a\bigr).
\ee
For $a=1$ we start with $c_0$ at $l_i$. An initial visit to wall $3$ is included in this convention. If there are no groups, only the estimate at $i$ is needed and it follows from~\eqref{eq:three-mixed-input} and the active margin.

\vskip.2cm
\noindent{\bf 3.} \emph{Two orders of differentiation.}
We use the formal Taylor coefficients $\mathcal T_y g=\sum_{p\geq0}y^p E^p g/p!$. Thus $\mathcal T_y$ preserves products and $\mathcal T_y(Eg)=\partial_y\mathcal T_y g$ through the available orders. In particular we differentiate the coefficients of $E$. Fix $1\leq b\leq n$. For $1\leq a\leq b$ we use the following weights and cutoffs
\bse
\bel{eq:three-mixed-weights}
 v_{a,p}=\frac{\ell^{-Ap}}{\mu_a\cdots\mu_{a+p-1}},\quad v_{a,0}=1,\qquad
{ 0\leq p\leq b-a,\qquad Q_b=N+10(n+1-b).}
\ee
For $0\leq w\leq r$ we take the norm of a polynomial $U$ in $y,\xi$ to be
\bel{eq:three-mixed-norm}
 |U|_{a,b;w}=
 \sum_{p=0}^{b-a}\sum_{k=0}^{Q_b}\sum_{\chi=0}^1
 v_{a,p}\frac{w^k}{k!}(w\sqrt D)^\chi
 \bigl|\ehat^k [y^p\xi^\chi]U(x_*)\bigr|.
\ee
\ese
We use the index $1$ for $c_0$ when estimating it. We call $p$ the inner order and $k+\chi$ the outer order. The latter counts the variation once. We use only finite Taylor coefficients and require no analyticity of the solution.

Since the $\mu_a$ are nondecreasing, $v_{a,p+q}\leq v_{a,p}v_{a,q}$ and $v_{a+1,p}\leq v_{a,p}$. The norms are submultiplicative by the ordered product rule. Restriction to a later index at the same $b$ costs at most one. For $a<b$ we have
\bse
\bel{eq:three-mixed-shifts}
 \bigl|\mu_a^{-1}\partial_y U\bigr|_{a+1,b;w}
 \leq M\ell^A |U|_{a,b;w},\qquad
 \Bigl|\mu_a\int_0^y V(v)\,dv\Bigr|_{a,b;w}
 \leq\ell^{-A}|V|_{a+1,b;w}.
\ee
Both estimates hold on the positive outer orders alone. Indeed $\mu_a v_{a,p+1}=\ell^{-A}v_{a+1,p}$. This choice avoids a comparison of the times at the two ends of the sequence at each differentiation.

For $A$ sufficiently large the lists of $F(l_i),c_0$ and $p_a$ have norm at most $\ell^C$ at their respective indices, the part with $p>0$ costs at most $\ell^{C-A}$ and the part with $k+\chi>0$ costs at most $\ell^C D^{-\tau}$. Here $C$ is independent of $A$. Indeed, for $p_a$ the unweighted coefficients after $k$ further derivatives cost at most $\ell^{C(p+k+1)}\mu_a^{p+k}$ by~\eqref{eq:three-mixed-input} and the time comparison within the group. When expanding $E^p$, we differentiate only the initial frame and the given field. At most $p+k$ differentiations, each choosing among at most $C(p+k+1)$ factors and components, suffice. The same estimate with $\sqrt{\widetilde t_i}$ in place of $\mu_a$ applies to the initial fields. Summation gives the bounds since $v_{a,p}\mu_a^p\leq\ell^{-Ap}$ and $r\mu_a\leq D^{-\tau}$.

We also need one spatial derivative estimated by decreasing only the outer cutoff. For a reference field $Y$ we have the formal identity
\bel{eq:three-mixed-commute}
 \mathcal T_y(Yg)=
 \biggl(\sum_{p\geq0}\frac{y^p}{p!}(\operatorname{ad} E)^p Y\biggr)\mathcal T_y g,
 \qquad (\operatorname{ad} E)Y=[E,Y].
\ee
\ese
Indeed the operator in parentheses is the conjugate of $Y$ by $\mathcal T_y$, as follows by differentiation in $y$. Its components in the reference frame have norm at most $\ell^C$ by the preceding count, using also the fixed Gevrey bounds for the commutators of the reference fields. Consequently at $w=r$ the cost of the derivative in~\eqref{eq:three-mixed-commute} is at most $\ell^C/r$ if we lower the outer cutoff by one. The factor $Q_b+1$ is included in $\ell^C$. This calculation also applies to the coefficient of $\xi$.

\vskip.2cm
\noindent{\bf 4.} \emph{The errors on an observed prefix.}
We prove by induction on $b$ that for $1\leq a\leq b$ the sum in~\eqref{eq:three-mixed-norm} for $\mathcal T_y c_a$ at $r$, with the single term $p=k=\chi=0$ omitted, is at most $\ell^{-8}$. For $c_1$ this follows from Step~{\bf 3} for every $b$ upon increasing $A$. Indeed a possible initial reflection at $3$ adds only the algebraic change of $S$ and discarded errors. The quotient at this first reflection uses $F(l_i)$ alone. In particular the positive outer orders of $c_1$ cost at most $\ell^C D^{-\tau}$.

Let $b\geq2$ and assume the result for $b-1$. We first show that for every $a<b$,
\bel{eq:three-mixed-remainder}
 |\mathcal T_y\mathcal R_a|_{a+1,b;r}\leq D^{-1/2+10\tau}.
\ee
{In this calculation we fix $a$ and use the inner weights of $a+1$ throughout, through $p_*=b-a-1$. We retain the bounds proved at every earlier stage of the induction. For group $d\leq a$ we use stage $d+p_*\leq b-1$. Its inner cutoff is exactly $p_*$ at $d$ and $v_{a+1,p}\leq v_{d,p}$. The available outer cutoff is
\begin{equation*}
 Q_{d+p_*}=Q_b+10(a+1-d).
\end{equation*}
The inverse of $c_d$ costs at most $C\ell$ by geometric expansion at its point value. Between $h_d$ and $h_{d+1}-1$ there are at most three physical passages by Step~{\bf 2}. We spend at most two outer orders at each passage and one more in differentiating a quotient error. Thus the loss fits within the ten orders assigned to this group. The initial fields cover also a possible visit to wall $3$ before $h_1$, since $Q-Q_{1+p_*}\geq10$. This use of the earlier stages makes the number of additional orders linear in $M$.}

Here are the estimates in chronological order, in these restricted norms. With an inverse bounded by $C\ell$ the wall integral $f_h$ costs at most $D^{-1/2+\tau}$ by~\eqref{eq:three-mixed-input} and~\eqref{eq:three-mixed-times}. For this application $h<h_{a+1}$, so $\sqrt{\widetilde t_h}\leq\mu_{a+1}$. The frame changes algebraically by a multiple of $f_h$ times a frame row. Thus its norm stays bounded by $\ell^C$ and the total change of the third row is at most $D^{-1/2+2\tau}$. The derivative term of~\eqref{eq:upper-transfer} costs at most $\ell^C D^{-1/2+\tau}/r\leq D^{3\tau}$ by~\eqref{eq:three-mixed-commute}. The algebraic factor differs from the identity by at most $C D^{-1/2+\tau}$. Summing the changes over at most $M$ passages gives
\be
 |\,\mathcal T_y F(l_h)\,| \leq D^{4\tau},\qquad
 \sum_{v<h}\bigl|\,\mathcal T_y\bigl((e^{f_v L_v}-1)F(l_v)\bigr)\,\bigr|
 \leq D^{-1/2+6\tau},
\ee
where the sum starts at $i$ and $L_v$ acts on the shear and torsion components of $F$. These estimates justify the successive inversions. At a first visit in a group we use $c_d$. At a repeated visit the change from $c_d$ is purely algebraic up to discarded errors. At wall $3$ the component $\vS_2{}^3$ has no derivative term at any earlier wall, by~\eqref{eq:spatial-impulse-operator}. Its positive orders at $i$ are small by Step~{\bf 3}. At either type of visit the preceding algebraic bound and the active margin at that visit give the inverse estimate before we use $f_h$. This proves the bounds successively, without using the inverse at $h_{a+1}$.

Finally the difference $u_h/C_h-2u_h/c_a$ costs at most $\ell^C D^{-1/2+\tau}D^{-1/2+6\tau}$. Applying $E$ costs at most $\ell^C/r$ with one order reserved. The term involving $E_h-E$ costs at most $D^{-1/2+2\tau}D^{3\tau}$. Together with the algebraic changes these estimates give~\eqref{eq:three-mixed-remainder}.

\vskip.2cm
\noindent{\bf 5.} \emph{Recovery of the inner derivatives before estimating the outer derivatives.}
We keep $b$ fixed and increase $w$ from zero to $r$. Suppose first that the sums with $p=0$, $k+\chi>0$ for all $c_a$, $1\leq a\leq b$, are at most $\ell^{-8}/2$. This holds at zero. Integrating~\eqref{eq:three-mixed-transfer} in the formal variable gives through degree $b-a$, for $a<b$,
\bse
\bel{eq:three-mixed-back}
 \frac{\mathcal T_y p_a}{\mathcal T_y c_a}
 =\frac{p_a}{c_a}+
 \mu_a\int_0^y\mathcal T_v(c_{a+1}-c_{a-1}-\mathcal R_a)\,dv .
\ee
The constant term in $y$ on the right includes all outer derivatives. Its inverse costs at most $\ell^C$ by~\eqref{eq:three-mixed-speed}, the free amplitudes and the bound at $p=0$. As long as the terms with $p>0$ of all $\mathcal T_y c_a$ cost at most one, the integral with its prefactor costs at most $\ell^{C-A}$ by~\eqref{eq:three-mixed-shifts} and~\eqref{eq:three-mixed-remainder}. At $a=b$ there is no inner derivative. Expanding the inverse on the right of~\eqref{eq:three-mixed-back} and multiplying by $\mathcal T_y p_a$ therefore bounds the terms with $p>0$ of $\mathcal T_y c_a$ by $\ell^{C'-A}$, with $C'$ independent of $A$. We fix $A$ large enough to make this less than $\ell^{-8}/4$. Replacing $y$ by $\theta y$, $0\leq\theta\leq1$, multiplies the integral estimate by at most $\theta$. Continuity from $\theta=0$ proves the improvement simultaneously at all indices. No outer order was spent in this inversion.

Let $B_a(w)$ be the sum with $k+\chi>0$ of $\mathcal T_y c_a$ over all the inner orders at index $a$. We return to~\eqref{eq:three-mixed-transfer} in the forward direction. Projection onto outer order zero preserves products and commutes with $\partial_y$. Subtracting the projection of the quotient from the quotient, we use the inverse bounds just obtained and the identity $U^{-1}-V^{-1}=U^{-1}(V-U)V^{-1}$. The first estimate in~\eqref{eq:three-mixed-shifts} now gives
\bel{eq:three-mixed-forward}
 B_{a+1}(w)\leq B_{a-1}(w)+\ell^{C_A}\bigl(B_a(w)+D^{-\tau}\bigr)
                   +D^{-1/2+10\tau},\qquad a<b .
\ee
\ese
The initial sums $B_0(w),B_1(w)$ are bounded by $\ell^C D^{-\tau}$. Since $1/2-10\tau>\tau$, iteration gives
\be
 \max_{1\leq a\leq b} B_a(w)
 \leq \ell^{C'_A M}D^{-\tau}\leq D^{-3\tau/4}
\ee
upon decreasing $c_\tau$ in~\eqref{eq:three-mixed-length}. This strictly improves the bound at $p=0$ for all large $D$. Continuity up to $w=r$ and the estimate for $p>0$ complete the induction on $b$.

\vskip.2cm
\noindent{\bf 6.} \emph{Return to the physical entrances.}
{After stage $n$ we repeat the chronological estimates of Step~{\bf 4} through $j-1$ with $p=0$. At group $d$ we use the bound obtained at stage $d$, through $Q_d=N+10(n+1-d)$ outer orders. This leaves ten orders for each group, including the last one. At a repeated visit the change from the first active value of the group costs at most $D^{-1/2+6\tau}$. At a visit to wall $3$ the same bound applies to the change from $\vS_2{}^3(l_i)/2$. The positive outer orders thus cost at most $2D^{-3\tau/4}$ at every entrance. The logarithm costs an additional factor $C\ell$ by the active margin, proving~\eqref{eq:three-mixed-result}.}

At $j$ the orders in~\eqref{eq:three-check-order}, with two more derivatives, are below $N$ for large $D$. Extracting a derivative costs at most $(k+1)/r$ at order $k$. The factors $(k+1)^{1-s}$ are bounded, and $z(l_j)/r=o(1)$. Thus $\Lambda_{j,*}\lesssim D^{1/2+\tau}$ with the actual cutoff $J_j^*$ of~\eqref{eq:log-center-sum}. By~\eqref{eq:log-center-comparison} the same bound holds for $\Lambda_{j,1}$ without any loss from the active margin. For the logarithm we use $1/2+\tau<\alpha$ and $1/2+\tau<1$. Removing the variation weight costs $C_L\varepsilon D^{\Gamma+\tau}$. These comparisons give~\eqref{eq:three-point-list}, including the variation of order zero, without taking a derivative of a transfer out of $j$.
\end{proof}

\begin{corollary}[A test at the center after summing the products]\label{cor:three-center-products}
For the vacuum solution in dimension $3$ with $\beta>2$ and the provisional bounds of~\autoref{prop:three-product-directions}, one has~\eqref{eq:three-weighted-first-only} if and only if, uniformly up to the observation,
\bel{eq:three-center-products}
 \sum_{l_i\leq t}\mathfrak m_i\sum_{p\in\mathscr I_i}
 \sum_{k=0}^{J_i^*}\frac{z_i^k}{(k!)^s}
 \Bigl(\sum_{|I|=k}\bigl|\ehat_I\mathscr Z_{i,p}(x_*)\bigr|^2\Bigr)^{1/2}
 =o_L(1).
\ee
Here $J_i^*=\lceil C_N(1+y_i)\ell_i\rceil$ as in~\eqref{eq:log-center-sum}. One forms the signed expression~\eqref{eq:three-product-direction} or~\eqref{eq:three-product-last-three} before taking the norm. One may use the local replacement~\eqref{eq:three-return-local}. The displayed derivative in each product is taken before the $k$ derivatives in the sum.
\end{corollary}
\begin{proof}
Let $\mathcal B$ be the sum in~\eqref{eq:three-center-directions} and $\mathcal C$ the sum in~\eqref{eq:three-center-products}. We first restrict the \emph{difference} in~\eqref{eq:three-product-comparison} to~\eqref{eq:three-center-norm}. This can only decrease its norm. The estimate for the change from $Y_{p,i}$ to $\overline Y_{p,i}$ in~\autoref{cor:three-center-directions} then gives
\be
 |\mathcal B-\mathcal C|\leq o_L(1)\bigl(1+\mathcal A_{\rm ent}(t)\bigr).
\ee
The same restriction applies to the error in~\eqref{eq:three-return-local}. In the direct implication $\mathcal B\lesssim\mathcal A_{\rm ent}(t)$. In the converse the proof of~\autoref{cor:three-center-directions} gives $\mathcal A_{\rm ent}(t)\lesssim\mathcal B+o_L(1)(1+\mathcal A_{\rm ent}(t))$. We substitute the preceding bound and absorb the term involving $\mathcal A_{\rm ent}(t)$. This uses the free bounds for the completed passages alone in estimating the two directions supplied by an exit. At the last unfinished passage the index set is unchanged.
\end{proof}

\begin{corollary}[The weighted sum up to the last observed entrance]\label{cor:three-mixed-total}
In the setting of~\autoref{prop:three-first-range}, let $j$ be the last observed entrance. Let $i_*$ be the first failure of~\eqref{eq:three-local-count} on the observed prefixes, with $i_*=\infty$ in the absence of a failure. Fix $0<\tau<1/64$. If $j<i_*$ or if~\eqref{eq:three-mixed-length} holds with $i=i_*$, one has
\bel{eq:three-mixed-total}
 \sum_{h\leq j}\ell_h^2\mathfrak b_h U_h\,\Lambda_{h,1}
{ \lesssim L^{-2}(\log L)^{4+3\beta/2}=o_L(1).}
\ee
With the corresponding bounds on the variation through $i_*-1$ as in~\autoref{lem:three-last-extension}, one also has~\eqref{eq:three-weak-var} at every observed entrance for some fixed exponent. Neither conclusion uses the exit at $j$.
\end{corollary}
\begin{proof}
{\noindent{\bf 1.} \emph{The bound at each entrance.}
Before $i_*$ we have $\Lambda_{h,1}\lesssim\sqrt{\widetilde t_h/L}$ by~\eqref{eq:three-block-jets}. For $i_*\leq h\leq j$ we apply~\autoref{prop:three-through-three} once, with $D=\widetilde t_j$. Its initial bounds follow from~\autoref{prop:three-block-entrances} as explained before the proof of~\autoref{lem:three-last-extension}. By~\eqref{eq:three-mixed-times} we have $D/\widetilde t_h=D^{o(1)}$, so $z_h/r=o(1)$ uniformly, for $z_h=z(l_h)$. Since $J_h^*+1\leq N$, taking one derivative out of the sum in~\eqref{eq:three-mixed-result} gives
\be
 \Lambda_{h,*}\lesssim r^{-1} D^{-\tau/2}
 \leq D^{1/2+\tau}\leq\widetilde t_h^{1/2+2\tau}.
\ee
The same upper bound up to a constant holds for $\Lambda_{h,1}$ by~\eqref{eq:log-center-comparison}. The cutoff $J_h^*$ uses the position at $l_h$, even though we have estimated all these lists at one radius.

\vskip.2cm
\noindent{\bf 2.} \emph{The contribution near the initial time.}
For a dyadic block of scale $B\leq L^8$, write $\ell_B={\log B}$. By~\autoref{cor:logarithmic-bounce-count} the number $m$ of entrances through this block is at most $C\ell_B^{1+\beta/2}$. Hence $m\xi_L=o_L(1)$ by~\eqref{eq:three-effective-size}. Using the first derivative in~\eqref{eq:three-initial-jets} and expanding the inverse about its value at the center, we obtain
\bse
\be
 \max_{h\in\mathcal J_B}\Lambda_{h,1}
 \lesssim \ell_B m\sqrt B/L
 \lesssim \ell_B^{2+\beta/2}\sqrt B/L .
\ee
Indeed $z_h\ell_B m\sqrt B/L=o_L(1)$ and the oscillation is rapidly decreasing. On the later blocks we use the preceding bound $\Lambda_{h,1}\lesssim B^{1/2+2\tau}$. Summing~\eqref{eq:three-entrance-dyadic} first up to $L^8$ and then beyond it gives
\be
 \begin{aligned}
 \mathcal A_{\rm ent}(l_j)
 &\lesssim L^{-1}\sum_{cL^2\leq B\leq L^8}
       B^{-1/2}\ell_B^{4+3\beta/2}
       +\sum_{B>L^8}B^{-1/2+2\tau}\ell_B^{2+\beta}\\
 &\lesssim L^{-2}(\log L)^{4+3\beta/2},
 \end{aligned}
\ee
\ese
since $-4+16\tau<-2$.

\vskip.2cm
\noindent{\bf 3.} \emph{The first variation.}
For the first variation the earlier bounds on $C_h'/C_h$ and $\log|C_h|$, together with the free amplitude, give a polynomial bound for $C_h'$ at $R_h/2$ of order $s_*$. Restriction to~\eqref{eq:three-check-order} costs at most $\ell_h^{Ck}$ at order $k$ in addition to $\widetilde t_h^{k/2}$, so~\eqref{eq:three-point-list} follows with $\gamma_2=1$. At the later entrances the same comparison follows from~\eqref{eq:three-mixed-result} and $D/\widetilde t_h=D^{o(1)}$, increasing $\gamma_1$ once. The tail and the comparison with the ball proved after~\eqref{eq:three-check-order} give~\eqref{eq:three-weak-var}. As in~\autoref{cor:three-mean-extension}, the bounded initial interval for the variation is covered by increasing $C_L$.}
\end{proof}

\section{Continuation beyond the first count threshold}\label{sec:hd-count}
\subsection{Beyond the count with only the provisional amplitudes}
We next dispense with the strong free bounds after the count first fails. The price is a shorter interval. Its length is measured by the changes between walls $1$ and $2$. Between two such changes the next active coefficient is affected only algebraically, even when the third vector of the frame changes. Thus we need to decrease the radius only once for a whole group of passages.

\begin{proposition}[Continuation after the first failure of the count]\label{prop:three-reduced-range}
In dimension $3$, take the vacuum solution in billiard time with the data, geometric margins and energy, velocity and transfer estimates of~\autoref{prop:three-pairs}, $\beta>2$ and $\Xi_{\vS}=\deltab\hder$. Use the initial family and rolling margins of~\autoref{prop:three-block-entrances}. Let $i=i_*$ be the first failure of~\eqref{eq:three-local-count} on the observed prefixes and $j$ the last entrance. If $i\leq j$, put $D=\widetilde t_j$, $\ell=\ell_j$. Remove the visits to wall $3$ in the list from $i$ to $j$ and let $g$ count the maximal groups with a common label in the remaining list. For each fixed $0<\tau<1/64$ there is $c_\tau>0$ such that, if
\bse
\bel{eq:three-reduced-length}
 2^g\log\ell\leq c_\tau\log D ,
\ee
then, with $r=D^{-1/2-\tau}$ and $N=\lceil\ell^{2+\beta/2}\rceil$, one has at every entrance $i\leq h\leq j$
\bel{eq:three-reduced-jets}
 \sum_{k=1}^N\frac{r^k}{k!}
 \bigl(|\ehat^k C_h(x_*)|+|\ehat^k G_h(x_*)|\bigr)
 \leq D^{-\tau/2},\qquad
 \Lambda_{h,1}\lesssim\widetilde t_h^{1/2+2\tau}.
\ee
\ese
Here $G_h=\log|C_h|$. Both in this range and when $j<i_*$ one has the weighted bound~\eqref{eq:three-mixed-total}, the two signed estimates of~\eqref{eq:three-pair-observed}, the profile~\eqref{eq:three-center-profile} and the additional exit test in the fourth case of~\autoref{prop:lamantin-comparison-variation} below. The estimates are uniform on the observed paths with common provisional constants. No exit at $j$ or bound~\eqref{eq:three-zero-target} beyond the counted prefix is required.
\end{proposition}

\begin{proof}
\noindent{\bf 1.} \emph{The data before the first transfer.}
On every prefix ending before $i$, the count proposition gives~\eqref{eq:three-block-jets} and the earlier logarithms used in~\autoref{lem:three-last-extension}. We use it only through the last completed transfer before $i$. The count concerns entrance data, so this includes the free flight up to the left trace at $l_i$. The bounds there also follow by continuity from times strictly before $l_i$. In particular no estimate on the change out of $i$ has been used.

Suppose $i\leq j$. Put $M=j-i+1$. The argument by interchanges in Step~{\bf 2} of~\autoref{prop:three-through-three} gives $M\leq 3g+1$. By~\eqref{eq:three-reduced-length}, $M=O(1+\log\ell)$, so~\eqref{eq:three-mixed-times} gives $D/\widetilde t_i\leq\ell^C$. Take $q_h=N+2(j-h)$ and write
\bse
\be
 |U|_{\rho,q}=\sum_{k=0}^q\frac{\rho^k}{k!}|\ehat^k U(x_*)|,\qquad
 |U|_{\rho,q,+}=\sum_{k=1}^q\frac{\rho^k}{k!}|\ehat^k U(x_*)|.
\ee
As in~\eqref{eq:three-mixed-input}, for $F=(\vS,\vT,P,P^{-1})$ and $k\leq q_i+3$ we obtain
\be
 |\ehat^k F(l_i,x_*)|\leq\ell^{C(k+1)}D^{k/2},\qquad
 |\ehat^k u_h(x_*)|\leq\ell^{C(k+1)}D^{(k-1)/2}.
\ee
\ese
For the first estimate we use Step~{\bf 1} of~\autoref{lem:three-last-extension} up to the incoming trace alone. For the second, the whole reflection product acts on the derivatives of the velocity at fixed cuts. Its bound at the incoming normal is $C\sqrt{\widetilde t_h}/L$ on the initial derivatives, as in Step~{\bf 1} of~\autoref{prop:three-initial-jets}. For $k\geq2$ this suffices since the initial Gevrey factorials through $q_i+3$ cost at most $\ell^{Ck}$. At orders zero and one we use $U_h\lesssim\widetilde t_h^{-1/2}$ and the free velocity derivative bound. In particular this estimate uses no upper bound for the later active amplitudes.

We use the completed transfers~\eqref{eq:upper-transfer} at fixed cuts with errors rapidly decreasing in $D$ through $q_i+1$ derivatives. For clarity, at each passage the unshifted estimates and the second line of~\eqref{eq:velocity-shifts} bound these derivatives, with two more orders, by $\exp(C(q_i+4)\log D)$, since $q_i+4$ is below the old cutoff by~\eqref{eq:three-frozen-cutoff-range}. At a common radius $D^{-P_0}$, $P_0$ sufficiently large, the active margin permits geometric inversion as in Steps~{\bf 1} and~{\bf 2} of~\autoref{lem:st-log-actual}. Undoing the weights costs $\exp(C(q_i+4)\log D)$. This is absorbed by the exponential decay of the discarded terms at $\widetilde t_i\geq D/\ell^C$. Thus only polynomial provisional amplitudes enter the control of the errors.

\vskip.2cm
\noindent{\bf 2.} \emph{The radius within a group.}
Attach the visits to wall $3$ between groups to the preceding group and keep a possible initial visit to wall $3$ separately. For a large fixed $A$ put
\bse
\bel{eq:three-reduced-radii}
 R^{(1)}=\ell^{-A},\qquad
 R^{(a+1)}=\ell^{-A}(R^{(a)})^2,\qquad
 \rho_a=R^{(a)}/\sqrt D .
\ee
By Step~{\bf 1}, at the start of the first group the positive sum of $F$ at $\rho_1$ is at most $\ell^{-4}$ and its full sum at most $1/R^{(1)}$, for $A$ large. If the first visit is to wall $3$, apply the same estimates there first with exponent $A_0$ fixed by Step~{\bf 1}. After this single transfer the full sum is at most $\ell^{C+ A_0}$ since the inverse costs $C\ell$ and a derivative costs at most $(q_i+1)\sqrt D\ell^{A_0}$. We then choose $A>2A_0+C+5$. If there is no group, only the incoming trace at this first visit is needed.

Suppose the two bounds hold at the start of group $a$ with radius $\rho_a$, and use the cutoff $q_h$ at entrance $h$. The frame has bounded norm there by the frame margin and the bound on positive orders. At the first passage the active margin gives an inverse of norm at most $C\ell$. Whenever this inverse estimate is available, the ordered product rule and Step~{\bf 1} give
\bel{eq:three-reduced-transfer}
 |f_h|_{\rho_a,q_h}\lesssim D^{-1/2}\ell^C,\qquad
 |\ehat f_h|_{\rho_a,q_h-1}\lesssim \ell^C/R^{(a)}.
\ee
\ese
Here $C$ is independent of $A$ once the initial choice is made. Indeed a derivative costs at most $(q_h+1)/\rho_a$ with the indicated cutoff loss. The frame changes algebraically by $O(D^{-1/2}\ell^C)$ in this norm. By~\eqref{eq:upper-transfer} the full sum of $F$ after the transfer is at most $\ell^C/R^{(a)}$, and the algebraic change alone costs at most $D^{-1/2}\ell^C/R^{(a)}$.

To justify the next inverse within the group, observe that the component $\vS_2{}^3$ never receives a differentiated integral. The other active component of the group receives none at its own wall or at wall $3$, by~\eqref{eq:three-transfer-table}. Its positive sum, and that of $\vS_2{}^3$, are therefore at most $\ell^{-4}+D^{-1/2}\ell^C/R^{(a)}$ after the preceding transfers of this group. There are at most three such passages. Since $(R^{(a)})^{-1}=\ell^{A(2^a-1)}\leq D^{\tau/4}$ for $a\leq g$ upon decreasing $c_\tau$, the active margin at the new entrance again gives the inverse bound. This proves~\eqref{eq:three-reduced-transfer} successively without an inverse at any inactive wall. In particular the change of the third vector has been included.

At the next group the positive sum is bounded by the preceding full sum times $\rho_{a+1}/\rho_a$, hence by $\ell^{C-A}$. The full sum is at most $1/R^{(a+1)}$. Fixing $A>C+5$ as well closes the induction. At any entrance the positive orders of $G_h$ at $\rho_a$ cost at most $C\ell$ times those of $C_h$ by the logarithmic series. Restriction to $r$ gains $r/\rho_a\leq D^{-3\tau/4}$. This proves the first estimate of~\eqref{eq:three-reduced-jets}, with the same argument at a possible initial wall $3$.

\vskip.2cm
\noindent{\bf 3.} \emph{Summation and the last exit.}
Since $J_h^*+1\leq N$ and $z_h/r=o_L(1)$, extracting one derivative gives $\Lambda_{h,*}\lesssim D^{1/2+\tau/2}$. The comparison~\eqref{eq:log-center-comparison} gives the second estimate of~\eqref{eq:three-reduced-jets}. We apply it in chronological order as in~\autoref{cor:three-center-budgets}. For an intermediate entrance the finite lists just estimated use only the completed transfers before that entrance. On the counted prefix we use~\eqref{eq:three-block-jets}. The blocks $B\leq L^8$ lie in this prefix by~\eqref{eq:three-longer-log} and $\xi_L\lesssim L^{-1/2}$. Step~{\bf 2} of~\autoref{cor:three-mixed-total} therefore gives~\eqref{eq:three-mixed-total} in both cases of the statement.

The profile follows from~\autoref{cor:three-center-budgets}. For the signed sums, reversing the earlier and later indices in~\eqref{eq:three-pair-shear} and~\eqref{eq:three-pair-torsion} bounds their absolute contributions by $C\mathcal A_{\rm ent}(l_j)+o_L(1)$ by~\eqref{eq:three-causal-tail}. This proves the two estimates on the ball by~\eqref{eq:three-pair-observed}. Finally $|f_h|\lesssim\ell_h U_h$ and $\ell_{\log}(r_b)/Z(r_b)\lesssim\ell_h\mathfrak b_h$ for $h\leq b$ give
\be
 \frac{\ell_{\log}(r_b)}{Z(r_b)}
 \Bigl|\sum_{h\leq b,\,A_h=1}f_h[\ve_2(l_h)G_h](x_*)\Bigr|
 \lesssim\sum_{h\leq b,\,A_h=1}\mathfrak m_h\Lambda_{h,*}
 \lesssim\mathcal A_{\rm ent}(l_j).
\ee
Indeed if $\ell_{\log}(r_b)\leq2\ell_h$, use monotonicity of $Z$ and $Z(l_h)\mathfrak b_h\gtrsim1$. Otherwise $\widetilde t_h\leq\sqrt{2+r_b}$ and the result follows from $Z(r_b)\gtrsim\sqrt{2+r_b}$ and the lower speed bound~\eqref{eq:three-log-speed}. This proves the additional test for every completed exit at wall $1$.
\end{proof}

\begin{proposition}[Continuation through successive alternations]\label{prop:three-linear-strings}
Take the three-dimensional vacuum solution in billiard time, the data and provisional estimates of~\autoref{prop:three-reduced-range}, with $\beta>2$ and $\Xi_{\vS}=\deltab\hder$. Start at the first failure $i=i_*$ of~\eqref{eq:three-local-count} and stop at any observed entrance $j\geq i$, with $D=\widetilde t_j$ and $\ell={\log D}$. Use the $g$ groups of~\autoref{prop:three-reduced-range}. Partition them in order into strings of the following two types.
\begin{enumerate}
\item A string of $m$ single visits alternating between walls $1$ and $2$, with no intervening wall $3$.
\item One group consisting of the return $2,3,2$, counted with $m=1$.
\end{enumerate}
Attach a separating visit to wall $3$ to the end of the preceding string, including a possible last visit. Let $m_1,\ldots,m_b$ denote the lengths so counted, with $\sum_{\nu=1}^b m_\nu=g$. For $0<\tau<1/64$ there is $c_\tau>0$ such that all the nonlinear conclusions of~\autoref{prop:three-reduced-range}, including~\eqref{eq:three-reduced-jets}, hold if
\bse
\bel{eq:three-string-cost}
 \biggl(\prod_{\nu=1}^b 2m_\nu\biggr)\log\ell
 \leq c_\tau\log D .
\ee
In particular, up to and including the first subsequent visit to wall $3$ it suffices that
\bel{eq:three-linear-length}
 g\log\ell\leq c_\tau'\log D .
\ee
\ese
The constants are independent of $L$, of the observation and of the path with the same provisional bounds. No upper estimate~\eqref{eq:three-zero-target} is required after $i$. One includes $l_j$ even if the last passage is unfinished.
\end{proposition}

\begin{proof}
\noindent{\bf 1.} \emph{The scales and the finite lists.}
Write $M=j-i+1$ and $N=\lceil\ell^{2+\beta/2}\rceil$. By~\autoref{lem:three-count-delay} the first entrance is at wall $1$ or $2$. The interchange argument in Step~{\bf 2} of~\autoref{prop:three-through-three} shows that a repeated label gives precisely $2,3,2$. Hence the indicated partition exists and $M\leq 3g+1$. The product in~\eqref{eq:three-string-cost} is at least $2^b$ and at least $2g$. Thus $b=O(\log\ell)$ and $M=O(\log D/\log\ell)$.

For a string starting at $p$ use the constant $v=\widetilde t_p^{-1/2}$ throughout the string. The ratio of any two entrance times, measured by $\widetilde t_h$, within a string is bounded by a fixed power of $\ell$. Indeed on an alternation the preserved sum $\vb^1+\vb^2$ is bounded below at $p$ by $c v\ell^{-7\beta/2}$ and above at $h$ by $C\widetilde t_h^{-1/2}\ell^{\beta/2}$, by Step~{\bf 2} of~\autoref{lem:three-speed-sums}. Across each of the bounded number of adjoining visits the same comparison follows from~\eqref{eq:three-radius-speed} and the reflection law in both directions. Consequently
\bse
\bel{aux33:eq:three-string-time}
 D/\widetilde t_i\leq\ell^{C(b+1)}=D^{o(1)},\qquad
 D^{-1/2}\leq v\leq D^{-1/2+o(1)} .
\ee
Use the sums $|\cdot|_{\rho,q}$ of Step~{\bf 1} of~\autoref{prop:three-reduced-range}, with the sum of absolute values over ordered derivatives. We begin with $q=N+8M+8$ orders. At a string with $a$ physical visits we reserve $8a$ orders, leaving $q-8a$ for the next string. Here $q$ denotes the current cutoff. In these lists products cost at most the product of the norms, and one reference derivative costs at most $q/\rho$ upon dropping one order.

Take $F=(\vS,\vT,P,P^{-1})$. At the start of a string we shall have, for some $A$,
\bel{eq:three-string-input}
 |F(l_p)|_{v\ell^{-A},q}\leq\ell^A,\qquad
 \max_{h\text{ in the string}}|\ehat^k (u_h/v)(x_*)|
       \leq \ell^{C(k+1)}v^{-k},\quad 0\leq k\leq q .
\ee
\ese
At the first entrance the field bound follows for fixed $A$ sufficiently large from Step~{\bf 1} of~\autoref{lem:three-last-extension} applied at $i$, since the preceding logarithms are controlled by the count. The velocity bound follows at every string from the whole reflection product as in Step~{\bf 1} of~\autoref{prop:three-reduced-range}, using the local time comparison above. The extra orders are allowed since $q$ is bounded by a fixed power of $\ell$ and lies below the old cutoff~\eqref{eq:three-frozen-cutoff-range}. In the rest of the proof the exponents denoted by $C$ are independent of $A$ and the lengths of the strings.

\vskip.2cm
\noindent{\bf 2.} \emph{Comparison at the fixed cuts.}
On an alternation use the dominant transfer~\eqref{eq:three-physical-step} with the actual fields at its first entrance. The difference from the actual solution is smaller than every inverse power of $D$ through $q-2a$ orders at the center, also for the logarithms of the active coefficients. We detail why this comparison is legitimate before obtaining any improved upper bound. On a common radius $D^{-P_0}$ with $P_0$ sufficiently large, the provisional bounds and the shifted estimates~\eqref{eq:velocity-shifts} give polynomial full sums and positive sums of the active coefficients smaller than $\ell^{-2}$. The inverse at each actual entrance costs $C\ell$. For lists differing from the actual lists by at most $\ell^{-3}$, the same inversion is valid. The difference of two inverses is bounded by $C\ell^2$ times the difference of the arguments. In the transfer each derivative costs at most $qD^{P_0}$ with one order reserved. All other factors have polynomial bounds. Thus one step with two orders reserved amplifies a difference by at most $D^C$. The discarded errors are exponentially small at their insertion times by the comparison in~\autoref{aux33:cor:three-actual-string}, using the polynomial bounds as in Step~{\bf 1} of~\autoref{prop:three-reduced-range}. By~\eqref{aux33:eq:three-string-time}, the accumulated factor $D^{CM}$ and the cost $\exp(Cq\log D)$ of removing the weights are both absorbed by $\exp(-c\widetilde t_i^{1/6})$. This closes the comparison by induction. It applies also to the velocity at every entrance. All uses of the dominant transfer below end before an intervening visit to wall $3$.

\vskip.2cm
\noindent{\bf 3.} \emph{The first coefficient of the string.}
Number the alternating visits locally from $1$ to $m$ and put $Q=|2C_1(x_*)|$. To bound the positive orders of the first coefficient we restrict~\eqref{eq:three-string-input} to
\bse
\be
 \rho_0=v\ell^{-2A-C_0},\qquad C_0>4 .
\ee
Then $|2C_1|_{\rho_0,q}\leq 2Q$ and $|(2C_1)^{-1}|_{\rho_0,q}\leq 2/Q$, since $Q\gtrsim\ell^{-1}$. The frame has bounded norm by its pointwise bound and the same restriction. The norms of $u_h/v$ and their inverses cost only a fixed power of $\ell$ by~\eqref{eq:three-string-input},~\eqref{eq:three-log-speed} and the comparison of times within the string. We use $A$ sufficiently large and $Q\leq 2\ell^A$.

In the notation of~\eqref{eq:three-fraction} define
\be
 b_h=g_h/v,\qquad
 \Phi(\xi)=v^{-1}\Psi_1(v^2\xi)=\sum_{k\geq0} a_k\xi^k .
\ee
The choice of $v$ is independent of space. We claim that for a fixed $C_1'$ and $0\leq k<m$,
\bel{eq:three-string-series}
 Q\,|a_k|_{\rho_0,q-2a-k}\leq
 \ell^{C_1'}\ell^{(2A+C_1')k}.
\ee
\ese
For $k=0$ this follows from $a_0=b_1$. To check the dependence on $A$ at all orders, apply~\eqref{eq:three-initial-series} to $\Phi$. The operator on the left becomes $vE-(d/v+\xi v\vT_3)\partial_\xi$. The quadratic term is $2C_1\Phi(\Phi-b_1)/\xi$. The other terms are the passive coefficient with a minus sign, terms linear in $\Phi$ with coefficients $vH,v\vT_3$ and terms with $v^2 V$ multiplying $\xi$ or $\Phi^2$, with the signs of~\eqref{eq:three-initial-series}. The divisor for $a_{k+1}$ is $2u_{k+2}/v$. In particular no inverse of a later transfer factor enters this calculation.

Multiply the recurrence by $Q$. The passive coefficient now costs at most $C\ell^{2A}$. The coefficients containing $v$ are bounded since $\ell^A\leq D^{\tau/4}$, as verified below. Each differentiation $vE$ costs at most $\ell^{2A+C}$. In the quadratic term the coefficient $2C_1/Q$ is bounded. To avoid a loss at every multiplication of two positive indices, we give the induction explicitly. Put $P_k=Q|a_k|_{\rho_0,q-2a-k}$. For a fixed $C_2$ large enough and $1\leq k<m-1$ we have
\bse
\be
 P_1\leq\ell^{2A+C_2},\qquad
 P_{k+1}\leq\ell^{C_2}\biggl(\ell^{2A}\Bigl(1+\sum_{j=0}^k P_j\Bigr)
   +\sum_{j=1}^k P_j P_{k+1-j}
   +\sum_{j=0}^k P_j P_{k-j}\biggr).
\ee
The estimate for $P_1$ is used only if $m\geq2$. With $C_3$ sufficiently large compared with $C_2$ and the fixed exponent bounding $m$, induction gives
\be
 P_k\leq \ell^{2Ak+C_3(2k-1)},\qquad 1\leq k<m .
\ee
\ese
Indeed the exponents of $C_3$ in the middle sum add to $2k$, leaving one power $\ell^{C_3}$ for the divisor and the sum. This proves~\eqref{eq:three-string-series}. Keeping $Q$ in the recurrence is essential when the first active coefficient is large.

\vskip.2cm
\noindent{\bf 4.} \emph{The signed sum before restriction of the radius.}
Let $\mathcal N$ act by multiplication by $k$ at spatial order $k$. It is a derivation on the finite lists by the ordered product rule. We use $q'=q-4a$ orders. For $0\leq\rho\leq\rho_0/2$, the positive orders of $\log|b_1|$ are small by Step~{\bf 3}. Suppose that the positive sums of $\log|b_h|$ at $\rho$ are at most one for every $h\leq m$. This holds at zero. Then
\bse
\be
 \sum_{h=1}^m |b_h|_{\rho,q'}\leq
 e\sum_{h=1}^m|b_h(x_*)|\lesssim\ell^C
\ee
by the incoming margins alone. Apply the cancellation~\eqref{eq:three-last-cancellation} with $X=\mathcal N$ to each prefix, using the constant scale $v$. The polynomial bound~\eqref{eq:three-cancellation-absolute} holds in the list norm by submultiplicativity. Since $\mathcal N\log|b_h|=\mathcal N\log|u_h|-\mathcal N\log|C_h|$, we obtain for $2\leq h\leq m$
\bel{eq:three-string-dilation}
 \begin{aligned}
 |\log|b_h||_{\rho,q',+}
 &\leq |\mathcal N\log|b_h||_{\rho,q'}
 \leq 2\sum_{k=1}^{h-1}
 \frac{(2\sum_{l=2}^h |b_l|_{\rho,q'})^{2k-1}}{(2k-1)!}
       |\mathcal N a_k|_{\rho,q'}\\
 &\leq (\rho/\rho_0)\ell^{2A(m-1)+C m}.
 \end{aligned}
\ee
\ese
Indeed at order $l\geq1$ one has $l(\rho/\rho_0)^l\leq 2\rho/\rho_0$. The last bound now follows from~\eqref{eq:three-string-series} and $1/Q\lesssim\ell$. The sum is formed with the actual signs in the cancellation identity before the estimate. Fix $C_4$ sufficiently large and take
\bel{eq:three-string-radius}
 B=2m(A+C_4),\qquad \rho_1=v\ell^{-B}.
\ee
The bound in~\eqref{eq:three-string-dilation} is at most $\ell^{-4}$ through $\rho_1$. Continuity proves the estimate simultaneously at all the alternating entrances. Thus each $b_h$ has full sum at most $\ell^C$ at $\rho_1$. The positive orders of $G_h=\log|C_h|$ are bounded there by the logarithmic sums for $b_h$ and $u_h/v$. No upper bound on the later $|C_h(x_*)|$ was used to recover these derivatives.

\vskip.2cm
\noindent{\bf 5.} \emph{The outgoing data and the change of frame.}
Return to the actual solution by Step~{\bf 2}. Each completed integral on the alternation has norm at most $v\ell^C$ at $\rho_1$ through $q'$ orders. After one derivative the cost is at most $\ell^{B+C}$. The frame evolves algebraically and has bounded norm since the sum of the undifferentiated integrals is $O(v\ell^C)$. The transfers~\eqref{eq:upper-transfer} therefore give
\bse
\bel{eq:three-string-output}
 \max_h |F(l_h)|_{\rho_1,q'-1}\leq\ell^{B+C},
 \qquad
 \sum_h\bigl|(e^{f_h L_h}-1)F(l_h)\bigr|_{\rho_1,q'-1}
 \leq v\ell^{B+C}.
\ee
The second sum is over completed visits in the string. Indeed the product of the algebraic multipliers is bounded by $\exp(Cv\ell^C)$ and the differentiated terms add over at most a fixed power of $\ell$ visits. The same full estimate holds at a reached exit.

At a separating visit to wall $3$, the component $\vS_2{}^3$ has received no differentiated integral. Its positive sum at entry is at most $\ell^{-C_0}+v\ell^{B+C}$ by restriction of the initial fields and~\eqref{eq:three-string-output}. This is $o(\ell^{-1})$. We may invert the active coefficient there and apply the transfer if the exit is reached. The change $I_h\ve_2(l_h)$ of the third vector is included in the outgoing frame. For a string consisting of $2,3,2$ alone we take $m=1$ in~\eqref{eq:three-string-radius}. At this radius the same argument applies first to $S$ and then to $\vS_2{}^3$ and $S$ successively. Neither component receives a differentiated integral at walls $2,3$. This proves~\eqref{eq:three-string-output} also in that case, with at most two cutoff orders spent per physical visit after the alternation. All estimates at an unfinished visit concern only its entrance.

Choose $C_5$ so that $B+C_5$ covers the exponent in~\eqref{eq:three-string-output}, including the separating transfer and the following free flight. At the next entrance the new value of $v$ is no larger. Thus~\eqref{eq:three-string-input} holds with
\bel{eq:three-string-budget}
 A_{\nu+1}=2m_\nu(A_\nu+C_4)+C_5,\qquad
 A_{\nu+1}\leq C_*\prod_{\lambda=1}^{\nu}2m_\lambda .
\ee
\ese
The second inequality follows by division by the partial product and summation, since each factor is at least two. The initial $A_1$ is fixed independently of the path. Choose $c_\tau$ in~\eqref{eq:three-string-cost} so small that $C_*c_\tau<\tau/4$. Thus $\ell^{A_\nu},\ell^{B+C_5}\leq D^{\tau/4}$ throughout, justifying the choices in the proof. The radii decrease also at a visit to wall $3$. No new initial radius is introduced there.

\vskip.2cm
\noindent{\bf 6.} \emph{Return to the entrance criterion.}
At every entrance the full sum of $C_h$ is at most $D^{\tau/4}$ at the corresponding $\rho_1$, and the positive sum of $G_h$ is bounded. Restriction to $r=D^{-1/2-\tau}$ gains $r/\rho_1\leq D^{-3\tau/4}$ on all positive orders. Taking $C_*c_\tau$ strictly below $\tau/4$ absorbs the fixed constants. At least $N$ orders remain. This gives the first estimate in~\eqref{eq:three-reduced-jets}. Since $\widetilde t_h=D^{1-o(1)}$, the comparison at $z_h$ and the entire summation in Step~{\bf 3} of~\autoref{prop:three-reduced-range} apply unchanged. This gives the weighted bound, both signed sums on the ball, the profile and the test for detection. For a single alternation $b=1$ and $m_1=g$, which proves~\eqref{eq:three-linear-length}.
\end{proof}

\begin{corollary}[Cancellation between successive reflections at walls $1$ and $2$]\label{cor:three-pairs}
Under~\autoref{prop:three-signed-increments} and~\autoref{cor:uniform-entry}, use the local count of~\autoref{lem:weighted-entrances}. On each dyadic block $D\leq 2+l_i<2D$ pair successive complete reflections at walls $1,2$ in disjoint pairs, restarting after each visit to wall $3$. At the intervening free times and at the entrances, respectively, suppose
\be
 \big|\ve_3\log|ST|\big|\lesssim D^{\nu_1}
 \quad\text{between paired reflections},\qquad
 \big|\ve_3(l_i)\log|C_i|\big|\lesssim D^{\nu_2}
 \quad\text{at entry}.
\ee
If $\nu_1<1/3$ and $\nu_2<1/2$, then $(ST)^{\rreg}$ is bounded uniformly up to the observation time, including inside the last passage.
\end{corollary}
The sum of absolute incoming speeds costs $D^{-1/3}$. The signed differences cost only $D^{-1/2}$ on each alternation, giving a different test on the derivatives.

\begin{proof}
\noindent{\bf 1.} \emph{The two weights.}
All the late entrances are incoming. At a selected time between two paired reflections the first coefficient has been preserved through its own bounce and the second differs from its next entrance value only by the free evolution. The same holds for their first derivatives and for $\ve_3$, up to rapidly decreasing errors. Both coefficients at the selected time are thus bounded away from zero by a constant times $(1+\log D)^{-1}$. Up to summable errors, the contribution of the pair to~\eqref{eq:three-signed-increments} is
\bse
\bel{eq:three-pair}
 -(u_i+u_{i+1})\,\ve_3\log|ST|
 +(u_{i+1}-u_i)\,\ve_3\log\Bigl|\frac{C_{A_i}}{C_{A_{i+1}}}\Bigr| .
\ee
Indeed $4C_1C_2=ST$. For either ordering $(A,B)=(1,2)$ or $(2,1)$, $G(w_A,w_B)=-2$ gives $u_{i+1}=w_B\cdot\vb(l_i)+2u_i$ up to rapid errors. Subtracting $u_i=w_A\cdot\vb(l_i)$ and using $w_1+w_2$ as a covector, we obtain
\be
 u_{i+1}-u_i=(\vb^1+\vb^2)(l_i,x_*)+\Obig_m(D^{-m})
\ee
\ese
for every fixed $m$. The leading term is nonnegative by causality, so the negative incoming velocities increase up to summable errors. Thus on each alternating sequence the sum of the absolute differences over disjoint pairs is bounded by the total increase over the sequence, up to rapidly decreasing errors. It is $\Obig(D^{-1/2})$ by the entrance speed estimate.

\vskip.2cm
\noindent{\bf 2.} \emph{The number of sequences.}
At a visit to wall $3$ we have $\va^3-\va^2\lesssim\rho$ and $\va^2\leq\rho$, so $\vatot/\rho$ is bounded. The local counting window at such an entrance has length comparable to $D$. Partitioning the block into a bounded number of shorter intervals and counting backwards from the last such visit in each gives $\Obig(1)$ visits to wall $3$ and hence $\Obig(1)$ sequences. Within each, the walls alternate by Step~{\bf 1} of~\autoref{prop:moving-entrance}. By~\eqref{eq:weighted-entrances} there are $\Obig(D^{1/6})$ entrances in all. Thus the first terms of~\eqref{eq:three-pair} cost $\Obig(D^{\nu_1-1/3})$, while the second terms, the unpaired entrances and the possible final term $2I_i(v)\,\ve_3(l_i)C_i$ cost $\Obig(D^{\nu_2-1/2})$. These estimates apply to every prefix. Summing over dyadic blocks and using the bounded remainder in~\eqref{eq:three-signed-increments} proves the claim.
\end{proof}

\begin{proposition}[Reduction to the derivative of the product at wall $2$]\label{prop:three-wall-two-cuts}
Under the assumptions of~\autoref{prop:three-signed-increments} and~\autoref{cor:uniform-entry}, use the local count of~\autoref{lem:weighted-entrances}. One uses only entrances and exits reached by the observation time.
\bei
\item \emph{Lower bounds at the selected times.} Omit wall $3$ from the list of late entrances. For each consecutive pair in this list mark the exit of the first passage if its wall is $2$ and the entrance of the second if its wall is $2$. Denote the marked times of entry or exit with $D\leq 2+v<2D$ by $\mathcal C_D$, with $D$ dyadic. At these times one has $|ST|\gtrsim (1+\log D)^{-2}$. An exit is thus selected when wall $2$ comes first and an entrance when it comes second.
\item \emph{Signed derivative sums.} Take $\mathcal I$ to consist of consecutive marked entrances or consecutive marked exits in $\mathcal C_D$, with no visit to wall $3$ between them. The transfer of the derivative of the product adds the exit values and subtracts the entrance values. To allow for cancellation within each list, including any initial portion, one sets
\bel{eq:three-wall-two-cost}
 \mathcal A_D=\max_{\mathcal I}\Bigl(
 \Bigl|\sum_{v\in\mathcal I}(\ve_3\log|ST|)(v,x_*)\Bigr|
 +\frac{1+\log D}{\sqrt D}\Bigl|\sum_{v\in\mathcal I}(\ehat\log|ST|)(v,x_*)\Bigr|\Bigr).
\ee
One includes the empty list. The first estimate below controls the active logarithmic derivative at each entrance with $A_i=1,2$ and $D\leq2+l_i<2D$. The second controls the corrected product at every reached time $t$.
\bse
\bel{eq:three-wall-two-derivative}
 \big|\ve_3(l_i)\log|C_i|\big|\lesssim 1+\sum_{D'\leq D} \mathcal A_{D'},
\ee
\bel{eq:three-wall-two-history}
 |(ST)^{\rreg}(t)|\lesssim 1+\sum_{D\leq 2+t}D^{-1/2} \mathcal A_D .
\ee
\ese
\item \emph{Averaged transverse derivative sums.} Both estimates hold with $\mathcal A_D^{\rm av}$ obtained by replacing only the second term of~\eqref{eq:three-wall-two-cost} by
\be
 \frac{1+\log D}{\sqrt D\,(1+\#\mathcal I)}
 \Bigl|\sum_{v\in\mathcal I}
 ((\ehat_1,\ehat_2)\log|ST|)(v,x_*)\Bigr|.
\ee
In this version one can omit this term on lists with no subsequent visit to wall $3$ through the observation time. In particular both tests of~\autoref{cor:three-pairs} hold if the individual derivatives of $\log|ST|$ in the moving direction $\ve_3$ and the two fixed directions $\ehat_1,\ehat_2$ are respectively $\Obig(D^{\nu_1})$ and $\Obig(D^{\nu_3})$ at the marked times of entry or exit, with $\nu_1<1/3$ and $\nu_3<1$.
\eei
\end{proposition}

\begin{proof}
\noindent{\bf 1.} \emph{The intervening visit to wall $3$.}
By~\eqref{Sdom} and~\eqref{Tdom}, $S$ is preserved at wall $2$, $T$ at walls $1,3$ and both on free epochs, up to rapidly decreasing errors through one fixed derivative. Thus wall $2$ supplies the lower bound on $S$, and an adjacent visit to wall $1$ supplies that on $T$ even across wall $3$. Successive late walls are distinct.

Consider the remaining sequence $2,3,2$ and write $z_A=w_A\cdot\va$. On the flight from the first exit at wall $2$ to the entrance at wall $3$, $\del_t(z_2+z_3)$ equals the incoming normal velocity at the last wall $2$ up to rapidly decreasing errors. Indeed $w_2\cdot R_3\vb=(w_2+w_3)\cdot\vb$. This velocity is negative with an inverse polynomial margin by~\eqref{eq:uniform-entry} and~\eqref{eq:finite-passage}. Since $\fsub(\vatot)$ is nondecreasing, $z_2+z_3-2\fsub(\vatot)$ decreases strictly and remains nonnegative by separation. At the two ends of the flight the switching height is below $\fsub(\vatot)$, first for $z_2$ and then for $z_3$. Thus $z_2-z_3$ changes sign, and at an interior crossing both heights are strictly above $\fsub(\vatot)$. In the first alternative of~\eqref{eq:rolling-coefficients} the only possible wall is now $1$. The second alternative bounds every coefficient. Either way $|T|=2|C_1|\geq2e^{-\hstop}$ there.

We transport this bound backwards to the first marked exit and forwards through wall $3$ to the marked entrance, using preservation of $T$ up to rapidly decreasing errors. By~\eqref{eq:finite-passage} each of these finitely many times is bounded by a fixed power of two plus the earliest time, so their logarithmic weights are comparable. Together with the active bound for $S$ this proves the product bound at both times. We make no division using a later entrance or exit unless it has already been reached.

\vskip.2cm
\noindent{\bf 2.} \emph{A fixed direction.}
For a fixed field $X$ write $d_T=X\log|T|$ and $B_X=X\log|ST|$ wherever used. Up to rapidly decreasing errors, at an intervening complete passage at wall $2$ we have
\bel{eq:three-transfer-log}
 d_T(r_i)-d_T(l_i)=B_X(r_i)-B_X(l_i).
\ee
Indeed the change in $X\log|ST|$ is entirely that of $d_T$ to this accuracy, since $X\log|S|$ is preserved. Between these passages $d_T$ is unchanged to the same accuracy. We use $d_T$ at wall $1$ and $B_X-d_T$ at wall $2$, without using a future exit. If the first late wall is $2$, we start with $X\log|S|$ and subtract it from $B_X$ only at a marked exit. The first late entrance is in a bounded interval by~\eqref{eq:finite-passage}, and the errors are summable by~\eqref{eq:weighted-entrances}.

\vskip.2cm
\noindent{\bf 3.} \emph{The direction at observation.}
The frame is bounded by~\eqref{Edom},~\eqref{eq:three-wall-force} and Gronwall's inequality. We freeze the coefficients in the fixed frame of $X=\ve_3(l_i)$ at the entrance under consideration. We use this single field to differentiate all earlier identities. In Step~{\bf 2} we sum over marked entrances and exits separately, splitting each dyadic block at visits to wall $3$. There are boundedly many lists per block. Within each list $\mathcal I$ the field $\ve_3$ is constant up to rapidly decreasing errors. Its difference from $X$ is in the span of $\ehat_1,\ehat_2$ by triangularity.

For a nonempty list before $l_i$, put $L=1+\log D$. We claim that
\bel{eq:three-backward-count}
 (1+\#\mathcal I)\max_{v\in\mathcal I}|X-\ve_3(v)|\lesssim L/\sqrt D .
\ee
If there is no intervening visit to wall $3$, this follows from rapid decay. Otherwise let $l_j$ be the first such entrance and put $R=2+l_j$. Summing the changes at \emph{all} subsequent visits through $l_i$ costs $\lesssim\sum_{k\geq0}(1+\log(2^k R))/\sqrt{2^kR}$. Hence the change of direction costs at most $C(1+\log R)/\sqrt R$ by Step~{\bf 2} of~\autoref{lem:corrected-three-variation}. At $l_j$ we have $\vatot\lesssim\sqrt R$ by~\autoref{cor:three-pairs}. By monotonicity of $\vatot$ and the radial estimate~\eqref{eq:ann-radial}, we have $\va_{\rm tot}^{\text{unit}}\lesssim\sqrt{R/D}$ on the preceding portion of the block. Consequently the backward counting window of~\autoref{lem:weighted-entrances} at any time on this portion has length at least $cD\sqrt{D/R}$, for a uniform $c>0$. Starting at the right endpoint, we cover the portion by at most $1+C\sqrt{R/D}$ such windows. Each contains a bounded number of complete reflections. At most two further passages meet its endpoints, and all sufficiently late complete passages are reflected by~\autoref{cor:uniform-entry} and~\autoref{prop:linear-depth}. Combining this estimate with the count on the entire block, we obtain $\#\mathcal I\lesssim\min(D^{1/6},\sqrt{R/D})$, allowing for passages crossing either endpoint. We use the second bound for $R\leq D^2$ and the first otherwise. This proves~\eqref{eq:three-backward-count}, also for lists of entrances to walls $1,2$ between visits to wall $3$. Since the difference acts on the sum of the fixed derivatives, both choices give~\eqref{eq:three-wall-two-derivative}.

\vskip.2cm
\noindent{\bf 4.} \emph{Summation over the past.}
In~\eqref{eq:three-pair} use $l_{i+1}$ for $1,2$ and $r_i$ for $2,1$. Within each alternating sequence these times form a single list in the block. The weights $u_i+u_{i+1}$ have supremum and total variation $\Obig(D^{-1/2})$ by Step~{\bf 1} of~\autoref{cor:three-pairs}. Index the pairs in chronological order by $j=p,\ldots,q$, write $a_j$ for the sum of their two incoming velocities and $b_j$ for the value of $\ve_3\log|ST|$ at the selected time. For $B_j=\sum_{k=p}^j b_k$ we have
\[
 \sum_{j=p}^q a_jb_j=a_qB_q+\sum_{j=p}^{q-1}(a_j-a_{j+1})B_j .
\]
Each $B_j$ is a sum over a consecutive portion of a single list in~\eqref{eq:three-wall-two-cost}. Thus the first terms cost at most $CD^{-1/2}\mathcal A_D$, with the same estimate for the averaged choice. The ratio in the second terms uses the active coefficients at their respective entrances up to summable errors. Thus by~\eqref{eq:three-wall-two-derivative} and the variation bound, these and the unpaired terms cost $CD^{-1/2}(1+\sum_{D'\leq D}\mathcal A_{D'})$. The same bound holds for the term $2I_i(v)\,\ve_3(l_i)C_i$ in the block containing the entrance to an unfinished bounce by Step~{\bf 2} of~\autoref{prop:three-signed-increments}. Exchanging the two finite sums and using $\sum_{D\geq D'}D^{-1/2}\lesssim(D')^{-1/2}$ uniformly in the last block proves~\eqref{eq:three-wall-two-history}. For the last assertion we use the second choice and $\#\mathcal C_D\lesssim D^{1/6}$. The cost per block is $\Obig(D^{\nu_1+1/6}+(1+\log D)D^{\nu_3-1/2})$, so we can take $\max(0,\nu_1+1/6,\nu_3-1/2)<\nu_2<1/2$ in~\autoref{cor:three-pairs}.
\end{proof}

\subsection{Separate estimates for the shear and torsion at free times}
\begin{proposition}[Separate bounds on shear and torsion at free times in dimension $n=3$]\label{prop:three-run}
Under the hypotheses of~\autoref{prop:three-wall-two-cuts} and the bootstrap bounds of~\autoref{prop:impulse-gradient}, let $v$ be a free time. Partition the late complete reflections up to $v$ into sequences at walls $1,2$ separated by visits to wall $3$. Let $N$ be the length of the last nonempty sequence, or zero if there is none. With $\ell=\log v$ and $1\leq\omega\leq1+\log\ell$, put
\bel{eq:three-run-cost}
 B_\omega(v)=1+\omega^{-1}\sup_{w\leq v,\ w\ \mathrm{free}} |(ST)^{\rreg}(w,x_*)|
 +\max_{\substack{r_i\leq v\\ A_i=1,2}} (\log l_i)
       |u_i\,\ve_3(l_i)\log|C_i|| ,
\ee
with an empty maximum equal to zero. On the whole ball one has
\bel{eq:three-run}
 \|S(v)\|_\infty+\|T(v)\|_\infty
 \lesssim B_\omega(v)\big(\qnum(v)+\ell(\omega+\sqrt{\omega N})\big).
\ee
These are upper bounds for the individual coefficients. Under the two derivative tests of~\autoref{cor:three-pairs}, $B_1(v)$ is uniformly bounded. In this case the two components satisfy the first line of~\eqref{std-rolling-zero} whenever $(1+N)(\log v)^2\lesssim\qnum(v)^2$.
\end{proposition}
Neither bound by itself guarantees persistence of the coefficients.

At $v=l_i$, $\ell\sqrt{\omega N}\leq(N+\omega\ell^2)/2$. Thus the right-hand side is at most $C B_\omega(l_i)\bar q_i$, even if the last alternation is short.

\begin{proof}
\noindent{\bf 1.} \emph{The first entrance of an alternation.}
We work at $x_*$. At an entrance to wall $3$, $\vatot/\rho$ is bounded by Step~{\bf 2} of~\autoref{cor:three-pairs}. The proof of~\eqref{eq:three-numerators} thus gives $|\ve_3\vb|\lesssim1$ there. During this passage $d=2\vbtot+\vb^1$ is fixed to leading order, and $\ve_3$ changes by $I_i\ve_2(l_i)$ to the same accuracy. Thus $|h|=|\ve_3 d|\lesssim1$ persists up to the next entrance by~\eqref{eq:upper-primitive} and the free estimates.

At the first entrance of a sequence following wall $3$, both factors have modulus at least $c/(\log l_1)$, numbering the sequence from $1$. For $1,3,2$ the first wall supplies the lower bound on $T$ and the last on $S$. For $2,3,2$, Step~{\bf 1} of~\autoref{prop:three-wall-two-cuts} treats the intervening wall $3$. In the sequence $2,3,1$ the change of $S$ across wall $3$ is $\Obig((1+\log D)D^{-1/2+\gamma_{\rm b}/6})$ by~\eqref{eq:upper-transfer} at scale $D$, which preserves the lower bound. The sequence $1,3,1$ is excluded by $G(w_1,w_3)=0$ and the strict outgoing sign after wall $1$. Thus $ST=(ST)^{\rreg}+2h$ bounds both factors by $C\omega B_\omega(v)(\log l_1)$. We may begin at a fixed late time, using bounded initial values for the first sequence and~\eqref{eq:finite-passage} up to its first entrance. If wall $3$ follows the last sequence before observation, we include its bounded algebraic change at the end.

\vskip.2cm
\noindent{\bf 2.} \emph{The quadratic profile.}
If $N=0$ the bounded initial and free contributions suffice. For $N>0$ put $D_1=2+l_1$, $\ell_N=\log r_N$ and $B=B_\omega(v)$. By~\eqref{eq:finite-passage}, $\ell\asymp \ell_N$ since at most one further passage at wall $3$ intervenes. At the first entrance write $s_0=\vb^1+\vb^2$, $u=u_1$, $g=\ve_3u$ and $\delta=\ve_3 s_0$. Here $g$ is bounded by~\eqref{eq:three-numerators}. For either first wall the null constraint and its derivative give the following identities up to rapidly decreasing errors
\bel{eq:three-slope}
 0=u^2/2-us_0/2+2s_0^2-ds_0,\qquad
 h=-(\xi+1/2)g+(2-\xi^2/2)\delta,\qquad \xi=-u/s_0 .
\ee
Indeed $u=2\vb^1$ or $u=s_0-2\vb^1$. Substituting $\vb^2=s_0-\vb^1$ into $G(\vb,\vb)=0$ up to the free error gives the first identity. Solving for $d$ gives $d=u^2/(2s_0)-u/2+2s_0$. Its derivatives with respect to $u$ and $s_0$ give the two coefficients of $g$ and $\delta$ in the second identity. By~\eqref{eq:uniform-entry} and the first identity, $s_0$ has an inverse polynomial lower bound. Both walls preserve $s_0$ and its first derivative up to rapidly decreasing errors, summable by~\eqref{eq:weighted-entrances}. Since $s_0\lesssim(2+r_N)^{-1/3}$ up to these errors, $2+r_N$ is polynomial in $D_1$. Thus $\ell_N\asymp1+\log D_1$ and the number of terms is polynomial in $D_1$.

The reflection law gives $u_i=u+(i-1)s_0$ and $\ve_3(l_i)u_i=g+(i-1)\delta$ up to rapidly decreasing errors. Thus $g$ fixes the initial derivative and $\delta$ its increment. Since every $u_i$ is negative, $\xi\geq N-1$ up to such errors. For $N\geq5$, \eqref{eq:three-slope} gives $\delta=-2g/\xi+\Obig(\xi^{-2})$. Write $(ST)_j$ for the product at the $j$-th exit, with $(ST)_0$ taken at the first entrance. Since $h$ increases by $\ve_3(l_i)u_i$ at each reflection, we obtain
\bel{eq:three-arc}
 (ST)_j=p_j+b_j,\qquad p_j=2g j\big(1-(j-1)/\xi\big),\qquad
 |b_j|\lesssim\omega B,\quad |b_j-b_{j-1}|\lesssim \xi^{-1}+B/\ell_N .
\ee
Indeed $(ST)_j=2h_j+(ST)_j^{\rreg}$. The slope error in the increment of $2h$ costs $\Obig(j/\xi^2)$, and~\eqref{eq:three-signed-increments} bounds each increment of $(ST)^{\rreg}$ by $CB/\ell_N$, since the algebraic errors in the proof of~\autoref{lem:corrected-three-variation} decay by a power of $D_1$. The sum of the slope errors is $\Obig(N^2/\xi^2)=\Obig(1)$. Rapid errors remain rapidly decreasing because the number of terms is polynomial in $D_1$. For $N<5$ the bounded increments of $h$ and the definition of $B$ give $|(ST)_j|\lesssim\omega B$.

\vskip.2cm
\noindent{\bf 3.} \emph{The two factors.}
Write $S_j,T_j$ for the two factors at exit $j$. At each intermediate time the adjacent wall conditions bound both inverse factors by $C\ell_N$. Hence $|S_j|+|T_j|\lesssim \ell_N |(ST)_j|$. At the final exit the protected factor retains its incoming value up to rapidly decreasing errors and its inverse still costs $C\ell_N$. Thus at this time the changing factor costs at most $C\ell_N|(ST)_N|$, and the other is bounded at the preceding free time. This settles bounded lengths. \par\noindent\emph{Small profile.} Put $y=\ell_N|g|/B$. For $y\leq y_0$ with a sufficiently large fixed $y_0$, \eqref{eq:three-arc} gives the required bound $C B(\omega \ell_N+N)$.

\noindent\emph{Dominant quadratic profile.} Suppose $y>y_0$. Where $|p_j|\leq C_*\omega B$ with $C_*$ sufficiently large we have the bound $C\ell_N\omega B$ as above. The quadratic profile has at most two monotone pieces, hence only a bounded number of remaining intervals. On each such interval $|(ST)_j|\asymp |p_j|$, and at its first selected time $|(ST)_j|\lesssim\omega B$ since the increments of $p_j$ are bounded. If the interval consists only of the final exit, the preceding argument suffices. Otherwise at this first selected time both $|S_j/T_j|$ and its inverse are bounded by $C\ell_N^2\omega B$, by the two lower bounds. Across the interval the change of $\log|S/T|$ is the alternating sum of the increments of $\log|(ST)_j|$ up to summable errors, since the two walls preserve opposite factors. The increments of $\log|p_j|$ are bounded and decreasing by concavity of $\log j+\log(\xi+1-j)$. Here $\xi+1-j$ is bounded away from zero since $\xi\geq N-1$ up to rapidly decreasing errors, $g$ is bounded and $|p_j|>C_*\omega B$. Thus the alternating sum is bounded. For the correction $\log|1+b_j/p_j|$, we choose $C_*$ so that $|b_j/p_j|\leq1/2$. The logarithm is then Lipschitz. In each difference we vary $1/p_j$ first, at cost $C\omega B|\Delta(1/p_j)|$, and then $b_j$, at cost $C(\xi^{-1}+B/\ell_N)/|p_j|$. Thus the total variation is bounded by
\be
 C\Bigl(\omega B\,\operatorname{Var}(1/p_j)+\frac{N}{\xi B}+\frac{B}{\ell_N}\sum_j |p_j|^{-1}\Bigr)
 \lesssim 1+\frac{\log(2+N)}{y}.
\ee
Indeed $1/p_j$ is monotone on at most two pieces and $\sum_j |p_j|^{-1}\lesssim\log(2+N)/|g|$ by the two linear factors of $p_j$. Since $|(ST)_j|\lesssim |g|N$ here, the resulting bound on the two factors is
\be
 |S_j|+|T_j|\lesssim B\ell_N\sqrt{\omega N}\,\sqrt{y/\ell_N}\,(2+N)^{C/y}.
\ee
Choose $y_0>4C$. For $N\leq\omega \ell_N^2$ the last two factors have bounded product. Its logarithm is convex in $\log y$, so we check $y=y_0$ and $y=C_1\ell_N$ using $\omega\lesssim 1+\log \ell_N$ and $|g|\leq C_1$. At $y_0$ the product is $\Obig(\ell_N^{-1/2+2C/y_0}\omega^{C/y_0})$, and at $C_1\ell_N$ its logarithm is bounded. For larger $N$ we use $C/y<1/4$, so their additional cost is at most a constant times $\sqrt{N/(\omega \ell_N^2)}$, giving $CBN$. The bound transfers to the whole ball by~\eqref{integrable-ell} and the fixed first derivative bounds~\eqref{eq:velocity-shifts}. Finally~\autoref{cor:three-pairs} bounds $(ST)^{\rreg}$, and $|u_i|\lesssim(2+l_i)^{-1/2}$ with $\nu_2<1/2$ absorbs the logarithm in the maximum in~\eqref{eq:three-run-cost}.
\end{proof}

\begin{corollary}[Control of the two changes at the center by the observed heights]\label{cor:height-linear-pairs}
In dimension $3$, take the transfer and speed estimates of~\autoref{prop:three-pairs} and~\eqref{eq:three-entrance-dyadic} through first contact, with $\beta>2$. At the center suppose that, for some $p>2$, the three sums $\Sigma_{1,i}^{\,2},\Sigma_{3,i}^{\,1},\Sigma_{2,i}^{\,1}$ of~\eqref{eq:three-pair-inner} are bounded in absolute value by $C\sqrt{\widetilde t_i}/\ell_i^p$ at the entrances where they occur. With the observed heights $M_j(t)$ of~\eqref{eq:lamantin-height-max}, put
\bel{eq:linear-height-prefix}
 \mathcal R_p(t)=\sum_{j\geq j_0}(1+j)^{1-p}M_j(t).
\ee
Then the two changes in~\eqref{eq:three-pair-shear} and~\eqref{eq:three-pair-torsion} are bounded by $C\mathcal R_p(t)+o_L(1)$ uniformly through $t$.

For the shear alone one can instead use~\eqref{eq:26-last-update} with this same $p>2$. If $\mathcal R_p(t)=o_L(1)$, this gives the protection and detection conclusions of~\autoref{cor:26-last-update} below under its other hypotheses. Under the stopped comparison and angular estimates of~\autoref{lem:lamantin-height-weight} below, the event $\sup_t\mathcal R_p(t)>\sqrt{d_L}$ up to that stop has probability $O_p(\sqrt{d_L})$, where
\bel{eq:linear-height-tail}
 d_L=\sum_{j\geq j_0}(1+j)^{1-p}\bigl(1+\log(1+j)\bigr)=o_L(1).
\ee
\end{corollary}
\begin{proof}
\noindent{\bf 1.} \emph{The deterministic estimate.}
For $2^j\leq\widetilde t_i<2^{j+1}$, the sum of $U_i$ up to $t$ is at most $C2^{-j/2}M_j(t)$ by telescoping from the first entrance as in~\autoref{lem:three-speed-tail}. At the last entrance $U_i\lesssim\mathfrak b_i$ suffices. Since $|I_i(v_i)|\lesssim\ell_i U_i$ up to rapidly decreasing errors, this interval contributes at most $C(1+j)^{1-p}M_j(t)$ apart from summable errors. For the alternative shear estimate, $W=\vS_1{}^3$ changes only by summable errors between an exit at wall $1$ and the next entrance to that wall. Thus $|W(l_i)|\lesssim\sqrt{\widetilde t_i}/\ell_i^p$ at wall $2$, by monotonicity at late times and the initial bound. Apply the same summation to $I_i(v_i)W(l_i)$ in~\eqref{eq:three-transfer-table}. This protects $C_3$ when $\mathcal R_p(t)=o_L(1)$. At the last update, $\ell(r)|W(r)|/Z(r)\lesssim\ell(r)^{1-p}$, so~\eqref{eq:last-shear-after} and the final passage argument apply.

\vskip.2cm
\noindent{\bf 2.} \emph{The stopped estimate.}
Write $\omega_j=(1+j)^{1-p}$ temporarily. The single-index case of~\eqref{eq:lamantin-height-tail} gives $\mathbb P(M_j^*>u)\lesssim\min(1,u^{-1})$. Integration yields
\be
 \mathbb E\min(1,\omega_jM_j^*)\lesssim \omega_j(1+\log(1/\omega_j)) .
\ee
If the sum before truncation exceeds $\sqrt{d_L}<1$, the truncated sum is at least $\sqrt{d_L}$. Summing the expectations and applying Markov's inequality proves the claim.
\end{proof}
\begin{proposition}[A test for the shear using the corrected product at wall $2$]\label{prop:corrected-shear-test}
Under the hypotheses of~\autoref{lem:projected-wall-velocity}, use the first derivative profile~\eqref{eq:three-center-profile} and work up to first contact in~\eqref{eq:elephant-gap}. Write $Q=ST-2\ve_3d$ with $d=2\vbtot+\vb^1$. For a completed visit $j$ to wall $1$, define at the center
\bse
\bel{eq:corrected-shear-history}
 \mathcal D_j^Q=\sum_{\substack{h<j\\ A_h=2}}
 \biggl(\frac{X_j Q(r_h)}{(ST)(r_h)}
              -\frac{X_j Q(l_h)}{(ST)(l_h)}\biggr).
\ee
Here $X_j$ is fixed by~\eqref{eq:projected-wall-field} at the entrance $l_j$ and acts at fixed times. At any completed exit $r_i$ from wall $1$ one has
\bel{eq:corrected-shear-sum}
 W(r_i)+\lambda_i^{\rm ang} S(r_i)
 =-\sum_{j\leq i,\ A_j=1} f_j\mathcal D_j^Q
     +O\bigl((2+r_i)^{1/3}\ell(r_i)^m\bigr)
\ee
\ese
for a fixed $m$. At the thresholds of~\autoref{lem:lamantin-last-update} below, protection of $C_3$ and detection by~\eqref{eq:lamantin-small-exit} follow if, uniformly through all observed times,
\bel{eq:corrected-shear-budget}
 \sum_{r_j\leq t,\ A_j=1}\ell_j^2\mathfrak b_j U_j\,|\mathcal D_j^Q|=o_L(1),
 \qquad \mathfrak b_j=\mathfrak b(l_j).
\ee
\end{proposition}
\begin{proof}
\noindent{\bf 1.} \emph{The earlier free endpoints.}
Freeze $X_j$ in the reference frame. At any earlier entrance or exit $v$, $X_j\vb$ is still proportional to $\vb$ up to rapidly decreasing errors. Indeed transport the relation of Step~{\bf 2} of~\autoref{lem:projected-wall-velocity} backwards with the same bounded $\kappa_j$. Each defect at time $w\geq v$ is multiplied by a product bounded polynomially in $2+w$ by the two endpoint bounds for $U,U^{-1}$. Summing first on dyadic intervals gives rapid decay in $2+v$ uniformly in $j$. Thus the proof of Step~{\bf 3} applies at $v$ and bounds $X_j\ehat_k\vb$ by $C L^{-1}\ell(v)^{\beta/2}$. The same tangent plane estimate applies to $\ehat_k\vb$ by the first derivative of the constraint.

Write $\ve_3=\sum_k a_k\ehat_k$. The derivative of the frame satisfies $|X_j a_k(v)|\lesssim 1+\Xi_{\vS}(v)$ by Step~{\bf 3} of~\autoref{prop:three-first-only}. For this estimate alone, the profile~\eqref{eq:three-center-profile} suffices by~\autoref{cor:three-center-budgets}. Indeed one sums the derivatives of the wall integrals in the algebraic frame transfers before estimating the bounded components of the shear and torsion. Consequently
\bel{eq:corrected-shear-frame}
 |X_j(\ve_3d)(v)|
 \leq\sum_k\bigl(|X_j a_k|\,|\ehat_k d|+|a_k|\,|X_j\ehat_k d|\bigr)(v)
 \lesssim (2+v)^{5/6}\ell(v)^m .
\ee

\vskip.2cm
\noindent{\bf 2.} \emph{The denominators.}
Here is a direct verification of the lower bounds of~\autoref{prop:three-wall-two-cuts} under the gap~\eqref{eq:elephant-gap} with $\vartheta<1$. On a free flight joining wall $2$ to a different wall in either order, $z_2-\fsub(\vatot)$ changes sign by the switching levels and ridge separation. At equality every wall height is at least $\fsub(\vatot)$. Thus the gap requires \emph{all} coefficients to have modulus at least $e^{-\hstop}/\vartheta$. Transport the bound for $T$ to the adjacent trace at wall $2$. The logarithms are comparable by the free flight estimate in~\autoref{cor:uniform-entry}. This works on both flights in $2,3,2$. Initially use the margin for $T$ until the first visit to wall $2$. Since $S$ is protected there, $|ST|\gtrsim\ell^{-2}$ at both traces for every $h<j$ with $A_h=2$. We used the later flight only after it had been observed. Differentiate the two nonzero factors there at fixed times, without differentiating the intermediate time of equality. Since $S$ is preserved at wall $2$ and $T$ elsewhere up to errors rapidly decreasing through one derivative, summing~\eqref{eq:three-transfer-log} gives
\bel{eq:corrected-shear-log}
 X_j\log|C_j|(l_j)
 = X_j\log|T|(t_0)+\mathcal D_j^Q
    +2\sum_{h<j,\ A_h=2}
       \biggl[\frac{X_j(\ve_3d)}{ST}\biggr]_{l_h}^{r_h}+O(1).
\ee
The initial term is bounded. By~\eqref{eq:corrected-shear-frame} and the logarithmic count the last sum is $O(\widetilde t_j^{5/6}\ell_j^m)$ after increasing $m$. Multiplication by $|f_j|\lesssim \ell_j U_j\lesssim \ell_j/\sqrt{\widetilde t_j}$ and summation in~\eqref{eq:projected-wall-sum} prove~\eqref{eq:corrected-shear-sum}.

\vskip.2cm
\noindent{\bf 3.} \emph{The later observations.}
At an entrance $l_i$ to wall $2$ take the last completed exit $r$ from wall $1$, or $t_0$ if none has occurred. Omit summable errors. Up to $l_i$, $W$ is unchanged since $r$, while $S$ changes by at most $C\mathfrak b(r)|W(r)|$ by Step~{\bf 1} of~\autoref{prop:relative-wall-shear} as long as $|C_3|\geq c_0/2$. Since $\lambda^{\rm ang}$ is bounded and $\mathfrak b(r)=o_L(1)$, we can absorb this last contribution to obtain
\bel{eq:corrected-shear-later}
 |W(l_i)|\lesssim |S(l_i)|+\widetilde t_i^{1/3}\ell_i^m
                     +\sum_{j<i,\ A_j=1}|f_j\mathcal D_j^Q| .
\ee
Multiply by $|I_i(v_i)|$. The first two terms have total cost $o_L(1)$ by~\eqref{eq:upper-primitive} and the logarithmic count. Reversing the sums for the third term costs at most a constant times~\eqref{eq:corrected-shear-budget}, since $\sum_{i>j}|I_i(v_i)|\lesssim\ell_j\mathfrak b_j$ by~\autoref{lem:three-speed-tail}. This proves protection by continuity. Finally $\ell(r)\mathfrak b(r)\lesssim\ell_j\mathfrak b_j$ for $l_j\leq r$, by monotonicity of $\mathfrak b$ and $\ell\asymp1+\log(1/\mathfrak b)$ at free times. Hence~\eqref{eq:corrected-shear-sum} gives
\be
 \mathfrak b(r)|W(r)|\leq o_L(1)\bigl(|S(r)|+\ell(r)^{-1}\bigr).
\ee
Step~{\bf 3} of~\autoref{prop:relative-wall-shear} gives detection. No exit from the current unfinished passage was used.
\end{proof}

\begin{corollary}[Protection and detection from the relative shear at completed exits]\label{cor:signed-shear-exits}
In dimension $3$, take the initial margins, active wall bounds and transfers of~\autoref{prop:relative-wall-shear} up to first contact, omitting~\eqref{eq:relative-wall-shear}. Use the common amplitude and estimates of~\autoref{prop:continuation-observed-speeds}. In the notation of~\autoref{prop:relative-wall-shear}, let $\mathcal R_k$ consist of the completed exits $r$ from wall $1$ with $k\leq y(r)<k+1$. Then protection of $C_3$ and detection by~\eqref{eq:lamantin-small-exit} follow if
\bel{eq:signed-shear-exits}
 \sum_{k\geq0}\max_{r\in\mathcal R_k}
   \frac{\mathfrak b(r)|W(r)|}{|S(r)|+\ell(r)^{-1}}=o_L(1)
\ee
uniformly on the observed intervals, with empty maxima zero. Equivalently, one can replace $W(r)$ in this test by
\bel{eq:signed-shear-derivatives}
 \sum_{r_j\leq r,\ A_j=1} f_j\,X_j\log|C_j|(l_j,x_*) .
\ee
Here one may take $X_j=\ve_2(l_j)$, or use~\eqref{eq:projected-wall-field} under~\autoref{lem:projected-wall-velocity}. In the latter case one may also replace $X_j\log|C_j|$ by $\mathcal D_j^Q$ under the trace and initial data hypotheses of~\autoref{prop:corrected-shear-test}.
\end{corollary}
\begin{proof}
\noindent{\bf 1.} \emph{The cost after the last update.}
Write $\eta_k$ for the maximum in~\eqref{eq:signed-shear-exits}. Work until a possible first loss of $|C_3|\geq c_0/2$. For a visit $i$ to wall $2$, let $r$ be the last preceding exit from wall $1$. If $r\in\mathcal R_k$, the argument of~\eqref{eq:relative-wall-drift} bounds the intervening change of $S$ by $C\eta_k(|S(r)|+\ell(r)^{-1})$ up to rapidly decreasing errors. Since $\sup_k\eta_k=o_L(1)$, replace $|S(r)|$ by $C(|S(l_i)|+\ell(r)^{-1})$ in this bound. By~\eqref{eq:three-transfer-table} and~\eqref{eq:upper-primitive}, the cost for $2C_3$ is therefore, up to summable errors,
\be
 |I_i(v_i) W(l_i)|\lesssim
 \eta_k e^k\bigl(U_i+\ell_i U_i/(1+k)\bigr).
\ee
At the first such $i$ we have $\mathfrak b_i\leq e^{-k}$ by~\eqref{bound-NGVb-corr}. The sum of $\ell_i U_i$ from that entrance on is at most $C(1+k)e^{-k}$ by the proof of~\eqref{eq:three-causal-tail}. Since $\ell_i\gtrsim 1+k$, the total cost for this $k$ is $O(\eta_k)$, including a last unfinished visit. Before the first update the initial bound for $W$ suffices. Summing excludes a first loss. The same intervening estimate, now with $\sup_k\eta_k$, gives detection by Step~{\bf 3} of~\autoref{prop:relative-wall-shear}.

\vskip.2cm
\noindent{\bf 2.} \emph{The signed expression.}
With $X_j=\ve_2(l_j)$, the sum in~\eqref{eq:signed-shear-derivatives} equals $-W(r)$ up to $O((2+r)^{1/3}\ell(r)^m)$ for a fixed $m$. Indeed, expand $\ve_2 f_j$ in~\eqref{eq:three-transfer-table}. The derivatives of $u_j$ cost at most a power of $\ell(r)$ after summation. The algebraic terms have the bound~\eqref{eq:relative-torsion-cost} using only the common amplitude. For the projected field,~\eqref{eq:projected-wall-sum} adds a bounded multiple of $S(r)$ to $W(r)$. Formula~\eqref{eq:corrected-shear-sum} gives the last replacement. Its proof uses the profile only to bound the first frame derivatives, which now follow from~\eqref{eq:observed-speed-primitives}. In the quotient of~\eqref{eq:signed-shear-exits} these errors are bounded by
\be
 C\mathfrak b(r)\bigl(1+(2+r)^{1/3}\ell(r)^{m+1}\bigr)
 \lesssim e^{-k}+(1+k)^{m+1+2\beta/3}e^{-k/3},
\ee
since $2+r\lesssim\mathfrak b(r)^{-2}(1+k)^{2\beta}$. Occupied intervals start at $k\geq\log L-O(1)$, so their total error is $o_L(1)$.
\end{proof}
In particular~\eqref{eq:corrected-shear-budget} suffices for the projected test. Each term $|f_j\mathcal D_j^Q|$ is charged only for $k\geq\lfloor y(l_j)\rfloor$, with total weight at most $C\ell_j\mathfrak b_j$. The converse estimate is not needed. The uniform bound for $\vT^1{}_{13}$ in~\eqref{std-rolling-zero} still requires a separate argument. Its weaker estimate~\eqref{eq:relative-torsion-growth} suffices whenever this component is multiplied by a subsequent wall integral.

\begin{lemma}[Incoming normal speeds during an alternation of walls $1$ and $2$]\label{lem:three-scales}
Under the hypotheses of~\autoref{prop:three-run}, number any nonempty alternation at walls $1,2$ from $1$. Write $Z=\va^1+\va^2$, $s_0=(\vb^1+\vb^2)(l_1)$ and $D_*=Z(l_1)/s_0$ at $x_*$. For dyadic $D$ one has
\bel{eq:three-scales}
 \sqrt D\max_{D\leq \widetilde t_i<2D}|u_i|
 \lesssim\frac{\sqrt{D/D_*}}{1+D/D_*},\qquad
 \sum_D\sqrt D\max_{D\leq \widetilde t_i<2D}|u_i|\lesssim1 .
\ee
Empty maxima are zero. The maxima include a last entrance even if the reflection is interrupted.
Returning to the original indices, for any fixed $1<\alpha<4/3$ and $X\geq2$ one has on the full history
\bel{eq:three-critical-weight}
 \sum_{\substack{X\leq \widetilde t_i<X^\alpha\\A_i=1,2}} \widetilde t_i^{1/3}\big(|u_i|+|\vb^1(l_i)|\big)\lesssim_\alpha 1 .
\ee
If the alternation starts after an exit from wall $3$ at time $r$, the number $N$ of its entrances up to the current time, including a possible last interrupted reflection, satisfies
\be
 N\lesssim (2+r)^{1/4}.
\ee
In particular $N=o(\Kmax(r))$ as $r\to\infty$ for the choice~\eqref{eq:maximum-pointwise-order}.
\end{lemma}

\begin{proof}
\noindent{\bf 1.} \emph{The time of passage.}
Put $Z_1=Z(l_1)$, $U_i=-u_i>0$ and $z_i=w_{A_i}\cdot\va$. We omit rapidly decreasing errors on this sequence, as in the proof of~\eqref{eq:three-slope}. At the first entrance, $Y=\sum_k\va^k(\vbtot-\vb^k)\asymp1$ gives $Z_1\vbtot\lesssim1$ and $\va^3 s_0\lesssim1$. Indeed the last two summands together are at least $\va^2(\vbtot+\vb^1)$, and $\vb^1\geq-\vbtot/3$ by causality in dimension $n=3$. Since $\rho^2\lesssim Z_1\va^3$, we get $s_0 \widetilde t_1\lesssim Z_1$. By~\eqref{eq:three-slope}, $s_0>0$ and $U_1^2\lesssim s_0/Z_1$.

The quantity $U_i Z+s_0z_i$ is constant during the incoming free flight since $\del_t z_i=-U_i$ and $\del_t Z=s_0$. The two heights sum to $Z$, and the reflection preserves $s_0$ with $U_{i+1}=U_i-s_0$. Thus for $\Xi_i=(U_i Z+s_0z_i)(l_i)$ the displacement formula of~\autoref{prop:single-wall-endpoints} gives
\bse
\be
 \Xi_{i+1}-\Xi_i=s_0\big(U_i(r_i-l_i)-z_i(l_i)-z_i(r_i)\big)
 =2s_0\log(U_i/|C_i|)\leq0
\ee
up to the same errors, since $U_i/|C_i|\lesssim\ell_i/\sqrt{\widetilde t_i}$. It follows that
\be
 U_i(Z_1+s_0\widetilde t_i)\lesssim U_i Z(l_i)\leq \Xi_i
 \lesssim \Xi_1\lesssim\sqrt{s_0 Z_1}.
\ee
\ese
This proves the first inequality in~\eqref{eq:three-scales}. Summing the two geometric series on opposite sides of $D_*$ proves the second.

\vskip.2cm
\noindent{\bf 2.} \emph{The last visit to wall $3$.}
At every entrance in the sequence we have $s_0\lesssim \widetilde t_i^{-1/2}$ since $\va^3s_0\lesssim Y$ and $\va^3\gtrsim\sqrt{\widetilde t_i}$. Thus $2|\vb^1(l_i)|\leq U_i+s_0\lesssim \widetilde t_i^{-1/2}$. The second bound in~\eqref{eq:three-scales} holds also with $|\vb^1(l_i)|$ in place of $U_i$, since the sum of $\sqrt D\,s_0$ up to the last block is bounded. Multiplying by the count $\Obig(D^{1/6})$ in~\eqref{eq:weighted-entrances} proves~\eqref{eq:three-critical-weight} on one alternation. In $[X,X^\alpha)$ all entrances before the last visit to wall $3$ together number at most $CX^{\alpha/8}$ by the count at that wall. Their total cost is $\Obig(X^{\alpha/8-1/6})$. The remaining entrances form a single alternation, which proves the claim.

\vskip.2cm
\noindent{\bf 3.} \emph{The individual weights.}
If the sequence starts just after wall $3$ and has length $N\geq5$, we set $\xi=U_1/s_0$ and obtain
\bse
\bel{eq:three-individual-weight}
 \widetilde t_i U_i^2\lesssim\frac{i(\xi+1-i)}{(1+\xi)^2},\qquad 1\leq i\leq N .
\ee
Indeed at the preceding exit $r$ from wall $3$, $\vatot(r)\asymp Z(r)\asymp\sqrt{2+r}$ by the radial bounds and the height of that wall. Thus $U_1\lesssim(2+r)^{-1/2}$ and $(l_1-r)U_1\leq z_1(r)$ up to rapidly decreasing errors. This gives $\widetilde t_1U_1\lesssim Z_1$. Since $\Xi_i\leq\Xi_1$ to the same accuracy, we obtain
\be
 U_i(\widetilde t_i-\widetilde t_1)\leq(i-1)Z_1+z_1(l_1)-z_i(l_i)\leq iZ_1 .
\ee
\ese
Consequently $\widetilde t_i U_i\lesssim iZ_1$. Multiplying by $U_i=s_0(\xi+1-i)$ and using $s_0 Z_1\xi^2\lesssim1$ from Step~{\bf 1} gives~\eqref{eq:three-individual-weight}, since $\xi\geq N-1$ up to rapidly decreasing errors. This argument uses only the incoming speed at $i$, even at the last entrance. The polynomial lower bound~\eqref{eq:uniform-entry} absorbs the discarded errors.

\vskip.2cm
\noindent{\bf 4.} \emph{The number of derivatives needed for one alternation.}
We count only up to the middle entrance. For $N\geq5$ let $j=\lceil N/2\rceil$. Since $U_N>0$, we have $U_j\geq U_1/2$ up to rapidly decreasing errors. By the null identity~\eqref{eq:three-slope} at both entrances, we obtain
\be
 \vbtot(l_j)\asymp d(l_j)
 \asymp U_j^2/s_0+U_j+s_0
 \asymp d(l_1)\asymp\vbtot(l_1).
\ee
Here $d=2\vbtot+\vb^1$ and the lower bounds used in Step~{\bf 1} justify the divisions. On the preceding free epoch $\vbtot(l_1)\asymp\vbtot(r)\gtrsim (2+r)^{-1/2}$ by $Y(r)\asymp1$ and Step~{\bf 3}. Since $\vbtot(l_j)\lesssim \widetilde t_j^{-1/3}$ by ridge separation, $\widetilde t_j\lesssim(2+r)^{3/2}$. The count~\eqref{eq:weighted-entrances} now gives $N\lesssim \qnum(l_j)\lesssim \widetilde t_j^{1/6}$. This argument uses no exit at the last entrance. Consequently a calculation costing one derivative per reflection uses only a vanishing fraction of the orders available at $r$.
\end{proof}

\par

\subsection{Opposite signs at walls \texorpdfstring{$1$ and $2$}{1 and 2}}
For $ST$ bounded away from zero, the increment of $\log|S/T|$ equals that of $\log|ST|$ at wall $1$ and its negative at wall $2$, up to rapidly decreasing errors. This controls both factors even for growing $(ST)^{\rreg}$.

At a free time $v$ put $q\coloneqq\qnum(v)$, $k\coloneqq\lceil\sqrt q\rceil$ and $\ell\coloneqq\log v$. Exactly $q-1$ passages have ended by $v$. Retain the completed late reflections at walls $1,2$ through $v$. With $\sigma_i=(-1)^{A_i+1}$ and $\Delta_i (ST)^{\rreg}=(ST)^{\rreg}(r_i)-(ST)^{\rreg}(l_i)$, define
\bel{eq:three-opposite}
 \mathfrak D(v)\coloneqq k+\max_{\mathcal J}\sum_{J\in\mathcal J}
 \Big|\sum_{i\in J}\sigma_i\Delta_i (ST)^{\rreg}\Big| .
\ee
The maximum runs over families of at most $k$ disjoint consecutive lists in the retained sequence. A list may cross any number of visits to wall $3$. All increments are evaluated at $x_*$.

\begin{proposition}[Bounds on shear and torsion from the signed increments]\label{prop:three-opposite}
Under the hypotheses of~\autoref{prop:three-run}, one has
\bel{eq:three-opposite-result}
 \sup_{\substack{w\leq v\\ w\ {\rm free}}}
 \big(\|S(w)\|_\infty+\|T(w)\|_\infty\big)
 \lesssim \ell\,q^{1/4}\mathfrak D(v).
\ee
\end{proposition}

If $\mathfrak D(v)\lesssim\sqrt q+\ell$, the right-hand side is $\Obig((q+\ell^2)^{5/4})$ and is $\Obig(q)$ when $\ell^4\lesssim q$. This estimate allows $(ST)^{\rreg}$ to grow.
\begin{proof}
\noindent{\bf 1.} \emph{The signed increments of the product.}
Put $A=\mathfrak D(v)$ in the proof. In~\eqref{eq:three-opposite} we can replace $(ST)^{\rreg}$ by $ST$ at a cost $\Obig(k)$. Indeed $ST-(ST)^{\rreg}=2Ed$, where $E=\ve_3$ and $d=2\vbtot+\vb^1$. At walls $1,2$ the field $E$ is preserved and $\Delta_i d=u_i$, whereas $\Delta_i\vb^1=-\sigma_i u_i$. Thus we obtain
\bse
\be
 \sigma_i\Delta_i(ST-(ST)^{\rreg})=-2\Delta_i(E\vb^1)
\ee
up to rapidly decreasing errors. The boundary terms are bounded by the proof of~\eqref{eq:three-numerators}, since the frame is bounded by the summability of its increments and $0\leq\va^1\leq\va^2\leq\va^3$ gives $\rho^2\geq6(\va^1)^2$ at every free time. At wall $3$ the missing change in $E\vb^1$ is $f_i\ve_2(l_i)\vb^1(l_i)$ to the same accuracy by~\eqref{eq:three-transfer-table}. The same dual norm estimate and the count at wall $3$ make these changes absolutely summable.

The absolute changes of $ST$ on free portions and at wall $3$ are also summable. Indeed at wall $3$ the change is $-f_i WT$ up to rapidly decreasing errors, with $W=\vS_1{}^3$ and $|f_i WT|\lesssim\ell_i \widetilde t_i^{-1/2+\gamma_{\rm b}/4}$. Grouping the retained singleton lists in batches of $k$, we therefore obtain
\be
 \max_i|\Delta_i(ST)|\lesssim A,\qquad
 \sum_i|\Delta_i(ST)|+\sup_{w\leq v,\ w\ {\rm free}}|(ST)(w,x_*)|\lesssim kA ,
\ee
\ese
since there are at most $q\leq k^2$ completed reflections.

\vskip.2cm
\noindent{\bf 2.} \emph{The logarithm of the ratio.}
Stop at the last retained exit. Consider a maximal string of consecutive selected times with $|ST|>C_*A$, including the two traces at wall $3$, where $C_*$ is large compared with the increment bound. The sign of $ST$ is constant there. On a retained passage with both ends in this range, put
\be
 b_i=\int_0^1\frac{ds}{(ST)(l_i)+s\Delta_i(ST)}.
\ee
The increment of $\log|S/T|$ is $\sigma_i b_i\Delta_i(ST)$ up to rapidly decreasing errors. All factors have polynomially bounded inverses here by the product lower bound and the bootstrap bounds. At wall $3$ the changes of the logarithm have bounded total cost since $T$ is preserved and the changes of $ST$ are summable.

Divide this portion at successive selected times whenever the accumulated absolute change of $ST$ reaches $A$. Each piece costs $\Obig(A)$ in variation, including the last increment, and there are $\Obig(k)$ pieces by Step~{\bf 1}. On each piece the supremum and total variation of $b_i$ are $\Obig(1/A)$, since the derivative of the inverse costs $\Obig(1/A^2)$. Summation by parts therefore bounds the change of the logarithm on that piece, apart from the summable errors, by $C/A$ times the largest absolute signed sum of $\Delta_i(ST)$ on a prefix. The maximizing prefixes are disjoint. Grouping them in families of at most $k$ lists, Step~{\bf 1} bounds the sum of these maxima by $CA$. Thus the ratio and its inverse change by bounded factors on the entire portion.

\vskip.2cm
\noindent{\bf 3.} \emph{The first and last selected times.}
At the first selected time of each such portion $|ST|\lesssim A$ by Step~{\bf 1}. At intermediate times between successive retained reflections both inverse factors cost $\Obig(\ell)$ by the proof of~\autoref{prop:three-wall-two-cuts}, including on $2,3,2$. On $1,3,2$ and $2,3,1$ we also use the small change $-f_i W$ of $S$ across wall $3$. Thus, if the first selected time is interior, the larger of $|S/T|,|T/S|$ there is $\Obig(\ell^2 A)$. The initial time costs a fixed constant. On the whole portion Step~{\bf 2} gives
\be
 (|S|+|T|)^2\lesssim \ell^2 A\,|ST|\lesssim \ell^2 k A^2 .
\ee
Where $|ST|\leq C_*A$, both factors cost $\Obig(\ell A)$ at intermediate times. At the last retained exit this argument still applies if the portion starts earlier. Otherwise $|ST|\lesssim A$ there. The protected factor retains its incoming bound and its inverse costs $\Obig(\ell)$, which bounds the other factor by $\Obig(\ell A)$. Finally we add the summable changes on free portions and the bounded change at a possible trailing visit to wall $3$. The extension from $x_*$ to the whole ball follows as in~\autoref{prop:three-run}.
\end{proof}

\begin{corollary}[Derivative of the shear to torsion ratio during an alternation]\label{cor:three-ratio-derivative}
Under the hypotheses of~\autoref{prop:three-opposite}, split the retained sequence at each visit to wall $3$. In each resulting alternation with first index $b$, put $g_i=U_i(E_i\log|S/T|)(l_i)$ for $i>b$. Suppose that for each consecutive list $I$ after $b$ in this alternation, including the empty list, one has
\bse
\bel{eq:three-ratio-derivative}
 |a_b|+\Big|\sum_{i\in I}\sigma_i g_i\Big|\lesssim1 .
\ee
Suppose also that, for every family $\mathcal I$ of at most $k+\lceil\ell\rceil$ disjoint lists of this kind, one has
\bel{eq:three-ratio-sum}
 \sum_{I\in\mathcal I}\Big|\sum_{i\in I}g_i\Big|\lesssim\sqrt q+\ell .
\ee
\ese
Then one has $\mathfrak D(v)\lesssim\sqrt q+\ell$.
\end{corollary}

For instance, $\sum_{i\ne b}|g_i|^2\lesssim1$ suffices for~\eqref{eq:three-ratio-sum} by Cauchy--Schwarz. This leaves the signs in~\eqref{eq:three-ratio-derivative} available for estimating the individual derivatives.

\begin{proof}
\noindent{\bf 1.} \emph{The decreasing speed.}
For consecutive visits within one alternation, the preceding coefficient and the field $E$ are preserved up to $l_i$. Both logarithms exist there by~\autoref{prop:three-wall-two-cuts}. Omitting rapidly decreasing errors as in~\autoref{lem:three-scales}, we obtain
\bse
\bel{eq:three-ratio-recurrence}
 a_i=\frac{U_i}{U_{i-1}}a_{i-1}-\sigma_i g_i,\qquad i>b .
\ee
Indeed $2C_i=T$ at wall $1$ and $2C_i=S$ at wall $2$. On iteration the source at $j$ has weight $U_i/U_j$. For fixed $i$ these weights increase from $U_i/U_{b+1}$ to $1$, since $U_j$ decreases by $s_0$ at each step. Summation by parts therefore gives
\be
 |a_i|\leq \frac{U_i}{U_b}|a_b|
   +\max_{b< h\leq i}\Big|\sum_{j=h}^i\sigma_j g_j\Big| .
\ee
\ese
The successive weight differences, including the first weight, are nonnegative and sum to one. Thus~\eqref{eq:three-ratio-derivative} gives $|a_i|\lesssim1$ even for small $U_i$. Recovering $E_i\log|C_i|$ alone would cost $U_i^{-1}$.

\vskip.2cm
\noindent{\bf 2.} \emph{The signed sum.}
Put $r_i^*=U_i/U_{i-1}$ in this proof. Multiplying~\eqref{eq:three-ratio-recurrence} by $\sigma_i/(1+r_i^*)$ gives
\be
 \frac{\sigma_i a_i+r_i^*\sigma_{i-1}a_{i-1}}{1+r_i^*}
 =-\frac{g_i}{1+r_i^*}.
\ee
Since $U_i=U_{i-1}-s_0$ up to rapidly decreasing errors, the corresponding affine weights $1/(1+r_i^*)$ increase and have variation at most one. On summing over any consecutive list the left-hand side differs from $\sum\sigma_i a_i$ by bounded endpoint terms and a term bounded by this variation times $\sup|a_i|$. Split the lists in~\eqref{eq:three-opposite} at visits to wall $3$. This gives at most $k+\Obig(\ell)$ pieces by Step~{\bf 2} of~\autoref{cor:three-pairs}. On each piece another summation by parts bounds the right-hand sum by twice the largest absolute sum of $g_i$ on a prefix. Grouping these disjoint prefixes in a bounded number of families as in~\eqref{eq:three-ratio-sum} gives the desired estimate.
\end{proof}

\par

\begin{lemma}[Separation along a long alternation]\label{lem:three-interior-cuts}
Under the hypotheses of~\autoref{lem:three-scales}, let the first $N\geq7$ consecutive entrances after a late exit from wall $3$ at time $r$ all be at walls $1,2$. The last bounce may still be in progress. Put $R=2+r$ and $z_A=w_A\cdot\va$ on the reference line labelled $x_*$. In the free epoch between passages $i$ and $i+1$ there is a selected time $c_i$ at which $z_1=z_2$. For $2\leq i<N$ one has
\bel{eq:three-interior-height}
 \min_{B\ne A_i} z_B\gtrsim N R^{1/4}\quad\text{on }[c_{i-1},c_i],
 \qquad z_{A_i}(c_{i-1}),\,z_{A_i}(c_i)\gtrsim\sqrt R .
\ee
\end{lemma}
\phantomsection\label{rates:use:28237}

\begin{proof}
\noindent{\bf 1.} \emph{The first two heights.}
As in~\autoref{lem:three-scales}, $Z=z_1+z_2=\va^1+\va^2$ is nondecreasing up to rapidly decreasing errors, and $Z(r)\asymp\sqrt R$. All times up to $l_N$ are polynomial in $R$ by the duration estimate~\eqref{eq:finite-passage} and the argument following~\eqref{eq:three-slope}. At exit $i$ we have $z_{A_i}=2\hsub/3\leq Z/3$ by ridge separation. At entrance $i+1$ the opposite height is at most $Z/6$. On this free epoch $z_{A_i}-z_{A_{i+1}}$ increases by the outgoing and incoming signs with polynomial margins. This gives $c_i$. During passage $i$ the active height stays below $Z/3$. Thus the other height is at least $Z/2$ throughout the enlarged interval.

\vskip.2cm
\noindent{\bf 2.} \emph{The third height.}
Up to rapidly decreasing errors, the null identity~\eqref{eq:three-slope} at entrance $i$ gives
\be
 4s_0\dot z_3=
 \begin{cases}
 U_i^2-4s_0^2,& A_i=1,\\
 (U_i-s_0)(U_i+3s_0),& A_i=2 ,
 \end{cases}
 \qquad U_i=-u_i,\qquad s_0=(\vb^1+\vb^2)(l_1).
\ee
Since $U_1/s_0\geq N-1$ up to the same errors, $\dot z_3\gtrsim U_1$ on the first outgoing flight. Indeed the first reflection subtracts either zero or $U_1$ from $\dot z_3$. Reaching $c_1$ requires an increase of at least $Z(r_1)/6$ in the outgoing height. Hence $z_3(c_1)\gtrsim\sqrt R$.

On $[c_1,l_N]$ the acceleration of $z_3$ is nonpositive up to rapidly decreasing errors, since $G(w_3,w_1)=0$, $G(w_3,w_2)=-1$ and wall $3$ is inactive. If $U_N\geq4s_0$, the final derivative is positive and the initial lower bound persists. Otherwise $\vbtot(l_N)\lesssim s_0\lesssim N^{-2}R^{-1/2}$ by~\eqref{eq:three-slope} at the two ends and $\vbtot(l_1)\lesssim R^{-1/2}$. The radial bound $Y\asymp1$ now gives $\vatot(l_N)\gtrsim N^2\sqrt R$. Ridge separation at this entrance yields $z_3(l_N)\gtrsim N R^{1/4}$. Concavity up to the integrated errors and $N\lesssim R^{1/4}$ from~\autoref{lem:three-scales} give~\eqref{eq:three-interior-height}.
\end{proof}

\begin{proposition}[Successive transfers between walls $1$ and $2$]\label{prop:three-scalar}
In the setting of~\autoref{lem:three-interior-cuts}, use the bootstrap bounds~\eqref{eq:velocity-shifts} of~\autoref{prop:impulse-gradient}. Along the integral curve of $E=\ve_3(c_1)$ through $x_*$, set
\be
 \widetilde u_i=w_{A_2}\cdot\vb(c_1)+(i-2)(\vb^1+\vb^2)(c_1).
\ee
There are explicit initial functions $m,X_1,X_2$ determined at $c_1$ by~\eqref{eq:three-change} below, with $m(x_*)=1$. Define successively
\bel{eq:three-scalar}
 X_{i+1}=X_{i-1}+2E\Bigl(\frac{m\widetilde u_i}{X_i}\Bigr),\qquad 2\leq i<N .
\ee
At $x_*$, up to errors decreasing faster than any power of $R$, one has
\bel{eq:three-scalar-read}
 X_i=2C_i,\qquad E\log|X_i|=\chi_i+\vT_3(l_i),\qquad 1\leq i\leq N .
\ee
Only derivatives through order $N$ of the data at the first selected time enter these expressions.
\end{proposition}

\begin{proof}
\noindent{\bf 1.} \emph{The exact reflection maps.}
First iterate the maps~\eqref{eq:three-transfer-table} without errors, beginning with the fields at $c_1$. Put $V=\vT^2{}_{13}$ and $I=-2\widetilde u_i/T$ at wall $1$, $I=-2\widetilde u_i/S$ at wall $2$. The fields $E,V,\vT_3$ are fixed. The normal velocities are $\widetilde u_i$ since the reflection preserves $\vb^1+\vb^2$ and reverses the active velocity. With initial values $(\alpha,\beta,m)=(1,0,1)$ at $x_*$ solve along the curve
\bse
\bel{eq:three-change}
\begin{aligned}
 E\alpha&=H\alpha/2+T\beta,\qquad E\beta=V\alpha-H\beta/2,\qquad Em=m\vT_3,\\
 \widetilde T&=T/\alpha^2,\qquad
 \widetilde S=m\big(\alpha^2 S+2\alpha\beta\,w_2\cdot\vb\big).
\end{aligned}
\ee
Take $X_1,X_2$ to be the transformed coefficients $\widetilde T,\widetilde S$ in the order of the first two walls. We keep $\beta,m$ fixed and change $\alpha$ only at wall $2$, by $\alpha^+=\alpha-I\beta$. Indeed $H^+=H-2IV$ and $T^+=T-EI+IH-I^2V$ give
\be
 E(\alpha-I\beta)=H^+\alpha^+/2+T^+\beta,\qquad E\beta=V\alpha^+-H^+\beta/2 .
\ee
Thus~\eqref{eq:three-change} persists, with the same initial values at $x_*$. At wall $1$ the velocity $w_2\cdot\vb$ increases by $2\widetilde u_i$. At wall $2$ it changes sign, so that $\widetilde S=m S\alpha\alpha^+$ on both sides. By differentiation we obtain
\bel{eq:three-scalar-change}
\begin{aligned}
 A_i=1:\quad &\Delta\widetilde S=-E(m\alpha^2 I),\qquad &&\Delta\widetilde T=0,\\
 A_i=2:\quad &\Delta\widetilde T=-E\big(I/(\alpha\alpha^+)\big),&&\Delta\widetilde S=0 .
\end{aligned}
\ee
\ese
Both differentiated expressions inside the parentheses equal $-2m\widetilde u_i/X_i$. This proves~\eqref{eq:three-scalar} wherever the divisions are defined. Only finitely many derivatives at $x_*$ are used.

\vskip.2cm
\noindent{\bf 2.} \emph{Comparison on the enlarged intervals.}
We justify the iteration in the original variables, without estimating derivatives of $\alpha,\beta,m$ separately. For $k\leq N+6$ use at $x_*$ the norm
\bse
\be
 \sum_{j=0}^k\frac{\delta^j}{j!}\sum_{|J|=j}|\ehat_J f|,\qquad \delta=R^{-P}.
\ee
It is submultiplicative by the ordered product rule. A fixed frame derivative costs at most $k/\delta$ on passing to order $k-1$. By~\autoref{lem:three-scales} the orders used lie below $\Kmax(r)$. The time range and the inverse radius are polynomial in $R$ for fixed radius prefactor. Thus~\eqref{eq:velocity-shifts} bounds the derivatives of order $j$ by $R^{C(j+1)}$, including the factorial weights since $j\leq N+6$. Choosing $P$ large, we bound the sum over orders of differentiation at least one by any prescribed fixed inverse power. The exponential of a height with negative sign therefore costs at most twice its scalar bound.

On $[c_{i-1},c_i]$ every inactive or subdominant term contains a bracket bounded by $\exp(-c N R^{1/4})$ by~\autoref{lem:subdom-brack} and~\eqref{eq:three-interior-height}. This estimate absorbs polynomial factors on decreasing $c>0$. In particular the active coefficient is constant to this accuracy. At $l_i$ its inverse costs $\Obig(\ell_i)$ by~\eqref{eq:rolling-coefficients}, hence also at the two selected times by expanding about the undifferentiated coefficient. For the active force we differentiate
\be
 (w_{A_i}\cdot\vb)^2+4C_{A_i}^2\exp(-2z_{A_i})
\ee
in time. The two active terms cancel. At both selected times the potential is exponentially small by~\eqref{eq:three-interior-height}. The incoming and outgoing signs and~\eqref{eq:uniform-entry} give a polynomial lower bound for the difference of the two normal velocities. Dividing the difference of squares by this difference gives the reflection law with the same exponential accuracy. Integrating the normal equation as in~\eqref{eq:upper-primitive} gives $I$ to this accuracy with the incoming values at $c_{i-1}$. In~\eqref{eq:upper-transfer} the polynomial in the primitive and the derivative of the primitive give exactly the table of Step~{\bf 1}. The fixed extra orders cover the differentiated discarded terms.

Start with zero discrepancy at $c_1$. Measure the discrepancy $\varepsilon_i$ at $c_i$ through order $N+1-i$. For clarity, let $k=N+1-i$. The incoming comparison is through $k+1$, and the inverse difference is the difference of the two coefficients times the negative product of their inverses. Each inverse has norm at most twice the reciprocal of its point value once the positive orders are sufficiently small. The single derivative in the table then costs at most $(k+1)R^P$, bounded by a fixed power of $R$ since $N\lesssim R^{1/4}$. The degree of the table and the number of its entries are fixed. The table has at most one spatial derivative and is polynomial in the fields and the inverse of the active wall coefficient. Subtracting the two tables and using the product estimate gives
\be
 \varepsilon_i\leq R^C\big(\varepsilon_{i-1}+\exp(-c N R^{1/4})\big).
\ee
\ese
Indeed, as long as $\varepsilon_{i-1}$ is smaller than a sufficiently high inverse power of $R$, the inverse of the computed coefficient has the same polynomial bound by the geometric series. Since $CN\log R=o(N R^{1/4})$, induction gives $\varepsilon_i\leq\exp(-c N R^{1/4}/2)$ throughout, for large $R$.

\vskip.2cm
\noindent{\bf 3.} \emph{Reading the entrance values.}
At $x_*$ the logarithmic derivatives of $\widetilde T,\widetilde S$ are respectively
\be
 E\log|T|-H,\qquad E\log|S|+\vT_3+H+2V(w_2\cdot\vb)/S .
\ee
On the incoming free portion the error in using the entrance instead of the selected time is rapidly decreasing through one derivative. We use this error only now, without iterating it. For the first passage we read backwards from $c_1$, since the transformed active coefficient is preserved. In particular for $A_1=2$ we have $H(c_1)=H(l_1)-2f_1V$ and $2V(w_2\cdot\vb)(c_1)/S(c_1)=f_1V$ to this accuracy. For the last passage we stop at $l_N$. This proves~\eqref{eq:three-scalar-read}.
\end{proof}

\par

\begin{lemma}[Transport of the angular derivative of the velocity between free times]\label{lem:three-orientation}
In the setting of~\autoref{prop:three-scalar}, for any two late free times $v\leq w$ one has
\bel{eq:three-orientation}
 \bigl|(-1)^{j(w)}\Omega_E(w)-(-1)^{j(v)}\Omega_E(v)\bigr|
 \lesssim \frac{\log v}{\sqrt{2+v}} .
\ee
On the alternation of~\autoref{lem:three-interior-cuts} one has
\be
 \sum_{i=1}^N |E_i u_i|\lesssim 1+N|\Omega_E(w)|,\qquad w\geq l_1\quad\text{free}.
\ee
\end{lemma}

\begin{proof}
\noindent{\bf 1.} \emph{The sign of the reflected derivative.}
For a null velocity and a tangent derivative we have
\be
 \vb\times X\vb=\frac12\Omega_X(\vbtot\mathbf 1-\vb),\qquad
 \Omega_X^2=2G(X\vb,X\vb).
\ee
Indeed both vectors in the cross product are orthogonal in the Euclidean metric to $\vbtot\mathbf 1-\vb$. Taking the scalar product with $\mathbf 1$ fixes the coefficient. At free times the identities hold to rapidly decreasing accuracy by the constraint and its derivative, since $\vbtot$ has a polynomial lower bound. Thus both angular derivatives are bounded by the argument for~\eqref{eq:three-numerators}. For a fixed field the sign reverses at each wall, since the reflection preserves $G$ and has determinant $-1$. More explicitly the cross product transforms by minus the inverse transpose, and $\vbtot\mathbf 1-\vb$ by the inverse transpose. By~\eqref{eq:three-transfer-table} the only further change of $\Omega_E$, up to rapidly decreasing errors, is $-f_i\Omega_F(l_i)$ at wall $3$. At that wall $\vbtot(l_i)\lesssim \widetilde t_i^{-1/2}$ by the radial bounds. There are boundedly many such entrances per dyadic block by~\autoref{cor:three-pairs}. Summing $\ell_i/\sqrt{\widetilde t_i}$ over them proves~\eqref{eq:three-orientation}.

\vskip.2cm
\noindent{\bf 2.} \emph{The first normal derivative.}
At $l_1$ put $\zeta=s_0/U_1$ and $\lambda=U_1^2/s_0$. With $g=E_1u_1$ and $\delta=E_1s_0$ as in~\eqref{eq:three-slope}, the third component of the cross product gives the following identity up to rapidly decreasing errors
\be
 -\lambda E_1\zeta=-g-\delta/\zeta=\sigma_1\Omega_E(l_1).
\ee
By~\eqref{eq:three-slope} and boundedness of $E_1d$ after wall $3$, $\delta=-2\zeta g+\Obig(\zeta^2)$. Hence $|g|\lesssim|\Omega_E(l_1)|+\zeta$. We sum $E_i u_i=g+(i-1)\delta$ using $N\zeta\lesssim1$. Finally~\eqref{eq:three-orientation} costs at most $CN(1+\log R)/\sqrt R\lesssim1$ by~\autoref{lem:three-scales}.
\end{proof}

\begin{proposition}[Transfer to the first entrance of the next alternation]\label{prop:three-cross-ratio}
In the setting of~\autoref{prop:three-opposite}, assume the two trace bounds used in~\eqref{eq:three-two-traces} for the completed passages under consideration. Let $a,j,c$ be consecutive indices with $A_j=3$ after a first visit to wall $3$ and put $\psi_i=(E_i\log|C_i|)(l_i)$. Choose $p=a-1$ on $2,3,2$ and $p=a$ otherwise. On setting $F_a=\ve_2(l_a)$, define
\bel{eq:three-cross-ratio}
 L_{ac}=
 \begin{cases}
 E_c\log|S(l_c)/T(l_a)|,&1,3,2,\\
 E_a\log|T(r_a)/S(l_a)|,&2,3,1,\\
 (E_a+f_j F_a)\log|S(l_c)/T(l_a)|,&2,3,2 .
 \end{cases}
\ee
At each return for which the solution reaches the exit at $c$ one has
\bel{eq:three-cross-error}
 U_c\lesssim U_p,\qquad
 U_c(\psi_c-\psi_p)=U_c L_{ac}+\Obig\big(\ell_j^2 \widetilde t_j^{-1/2+\gamma_{\rm b}/4}\big).
\ee
At the first entrance of each alternating sequence up to the current time one has
\bel{eq:three-first-return}
 \max_b |a_b|\lesssim 1+\max_{a,c}U_c|L_{ac}|
                 +\max_I\Big|\sum_{i\in I}\sigma_i g_i\Big|,
\ee
where $b,I$ are as in~\autoref{cor:three-ratio-derivative}. If the bounce starting at the last entrance $c$ is still in progress, use $\psi_c-\psi_p$ for $L_{ac}$ on $2,3,1$ and $2,3,2$.
\end{proposition}

\begin{proof}
\noindent{\bf 1.} \emph{The choice of the earlier entrance.}
We omit rapidly decreasing errors at the fixed times. On $1,3,2$ write $(x,y,z)=\vb(l_a)$. Then $x<0$ and $z\geq -x$ by causality. Reflecting successively gives $U_c=-3x-z\leq -2x=U_a$. On $2,3,1$, writing $(x,y,z)=\vb(l_a)$, we have $x>0$, $y<0$, $U_a=x-y$ and $U_c=-2y$. On $2,3,2$ the preceding wall is $1$, since four consecutive interchanges are impossible. Thus $U_{a-1}=2x$ and $U_c=y-z\leq 2x$ by causality and $y<x$.

\vskip.2cm
\noindent{\bf 2.} \emph{The change of direction.}
On $1,3,2$ we have $E_c=E_a+f_jF_a$. Hence the error before multiplication by $U_c$ is $f_j F_a\log|T(l_a)|$. On $2,3,1$, $T(l_c)=T(r_a)$ and the error is $f_j\ve_2(l_c)\log|T(l_c)|$. On $2,3,2$, $T(l_a)=T(l_p)$, $E_a=E_p$ and $F_a=F_p$. Since $E_c=E_a+f_j(F_a+f_a\ve_1)$, the error is $f_j F_p\log|T(l_p)|+f_j f_a\ve_1\log|S(l_c)|$. We apply~\eqref{eq:three-two-traces} at $p$ or $c$, as appropriate, with $|f_j|\lesssim\ell_j \widetilde t_j^{-1/2}$, $|f_a|\lesssim1$ and $\bar q_p+\bar q_c\lesssim \widetilde t_j^{1/8}$ by the count at wall $3$. Only the last two cases use the exit at $c$.

\vskip.2cm
\noindent{\bf 3.} \emph{Summation over earlier alternations.}
Let $b$ start the alternation ending at $a$. By~\eqref{eq:three-ratio-recurrence} and~\eqref{eq:three-cross-error}, we obtain
\bse
\be
 a_c=\frac{U_c}{U_b}a_b-\sum_{b<i\leq p}\frac{U_c}{U_i}\sigma_i g_i
        +U_c L_{ac}+\Obig\big(\ell_j^2 \widetilde t_j^{-1/2+\gamma_{\rm b}/4}\big).
\ee
Since $U_c/U_i$ increases to a bounded value, summation by parts gives the last term of~\eqref{eq:three-first-return}.

Put $s_0=(\vb^1+\vb^2)(l_b)$, $d_b=d(l_b)$ and $N=a-b+1$. The signs at the two visits to wall $3$ give $s_0\leq U_b$ and $U_a\leq3s_0$ by the formulas for $\dot z_3$ in~\autoref{lem:three-interior-cuts}, subtracting $U_a$ at wall $2$. Thus $U_b=U_a+(N-1)s_0\leq(N+2)s_0$. By~\eqref{eq:three-slope} and~\eqref{eq:three-cancellations} with $\Delta_i d=u_i$, we have
\be
 d_b\asymp U_b^2/s_0,\qquad
 d_c\lesssim s_0\lesssim U_b,\qquad
 d_b-d_c=\sum_{i=b}^a U_i\geq N U_b/2\gtrsim d_b .
\ee
\ese
Indeed $d$ is preserved at wall $3$ and $d(l_a)\lesssim s_0$. The polynomial speed bounds absorb the rapid errors. Thus $d_c\leq\theta d_b$ for fixed $\theta<1$ at late returns. The ratios $U_c/U_b$ telescope over $k$ returns to at most $C\theta^{k-1}$ since $d_c\lesssim U_b$ on the first and $U_c\lesssim d_c$ on the last. Summing the series and bounding the initial segment by~\eqref{eq:three-slope} and~\eqref{eq:finite-passage} gives~\eqref{eq:three-first-return}. Summing also over the final index gives $\sum_b|a_b|\lesssim 1+\sum_{a,c}U_c|L_{ac}|+\sum_{i\ne b}|g_i|$, since the errors are summable at wall $3$.
\end{proof}

\section{Changes in shear and torsion at successive reflections}\label{sec:three-changes}
\subsection{Successive reflections at the first two walls}
\label{subsec:two-wall-count}

Take fixed free times before and after each complete reflection on an alternating sequence of walls $1,2$. On this sequence write $X=\ve_3\vb$, $x_A=w_A\cdot X$ and $h=2X_{\rm tot}+X^1$. Thus $ST=(ST)^{\rreg}+2h$ by~\eqref{eq:corrected-product-three}. In the exact reflection law the two updates are
\be
 R_1\colon (x_1,x_2,h)\mapsto(-x_1,x_2+2x_1,h+x_1),\qquad R_2\colon (x_1,x_2,h)\mapsto(x_1+2x_2,-x_2,h+x_2).
\ee
Indeed $G(w_1,w_2)=-2$, and the frame equations at these two walls leave $\ve_3$ fixed. Thus $x_1+x_2=X^1+X^2$ is invariant. The increment of $ST$ at wall $A$ equals $2x_A$ plus the change of $(ST)^{\rreg}$ and the error in the reflected derivative. Since wall $1$ protects $T$ and wall $2$ protects $S$, the contributions from the reflection of $X$ to the changes of the other factors are $2x_1/T$ and $2x_2/S$, respectively, at nonzero incoming denominators. The change of the corrected product must be included separately.

\paragraph{Accumulation of the errors.}
In this calculation write $g_i$ for the incoming $x_{A_i}$, $\delta_i$ for the incoming $x_1+x_2$, and $h_{i-1},h_i$ for the values of $h$ at the two free times surrounding step $i$. Including the intervening flights, write
\bse
\bel{eq:two-wall-increment-errors}
 h_i-h_{i-1}=g_i+\varepsilon_i,\qquad g_{i+1}=g_i+\delta_i+r_i,\qquad \delta_{i+1}=\delta_i+s_i .
\ee
For $N$ complete reflections the first identity holds through $i=N$ and the other two through $i=N-1$. Define $a_i=g_N-(N-i)\delta_N$. Solving the last two equations backwards gives
\bel{eq:two-wall-backward-fit}
 g_i-a_i=\sum_{j=i}^{N-1}\big((j-i+1)s_j-r_j\big),\qquad
 \sum_{i=1}^N |g_i-a_i|
 \leq\sum_{j=1}^{N-1}\Bigl(j|r_j|+\frac{j(j+1)}2|s_j|\Bigr).
\ee
The weight of a defect thus counts only the reflections preceding it. If the differentiated reflection, frame and flight defects are rapidly decreasing in $2+l_i$, the right-hand side and $\sum_i|\varepsilon_i|$ are rapidly decreasing in $2+l_1$, uniformly in $N$, by~\eqref{eq:weighted-entrances}. Indeed $i\lesssim(2+l_i)^{1/6}$ and the same bound holds for the number of terms in a dyadic block. In particular we have
\be
 h_k=h_0+k a_1+\frac{k(k-1)}2 \delta_N+\sum_{i=1}^k(\varepsilon_i+g_i-a_i).
\ee
\ese
The estimate also holds on any suffix of the string. One may take $N$ to be the number of reflections already completed, independently of the next passage.

\begin{proposition}[Number of visits with a small longitudinal derivative during an alternation]\label{prop:count-small-product}
On such an alternation assume rapidly decreasing defects in~\eqref{eq:two-wall-increment-errors} and the count in~\eqref{eq:weighted-entrances}. Suppose $G(X,X)\geq c>0$ at free times. For every fixed $H>0$, the number of selected times with $|h|\leq H$ is bounded by a constant depending on $c,H$ and the uniform estimates, independently of the length of the sequence. In particular, if $|(ST)^{\rreg}|\leq M$, this bounds the number of selected times with $|ST|\leq1$ by taking $H=(M+1)/2$.
\end{proposition}
\begin{proof}
\noindent{\bf 1.} \emph{The first visit.}
Discard the selected times before the first visit to $[-H,H]$ and start the indexing there. There is nothing to prove if no reflection remains. Since $x_1=2X^1$, $x_2=X^2-X^1$ and $h=3X^1+2X^2+2X^3$, we have at this time
\be
 c\leq G(X,X)\lesssim (|g_1|+|\delta_1|)(H+|g_1|+|\delta_1|).
\ee
Indeed the $(X^3)^2$ terms cancel in the Lorentzian form. The estimate for $g_1-a_1$ in~\eqref{eq:two-wall-backward-fit} and the sum of the errors in $\delta_i$ imply $|a_1|+|\delta_N|\geq c_1>0$ for all sufficiently late starts. An initial compact interval costs a bounded number of selected times by~\eqref{eq:weighted-entrances}.

\vskip.2cm
\noindent{\bf 2.} \emph{Subsequent visits.}
For any further visit, the formula for $h_k$ following~\eqref{eq:two-wall-backward-fit} gives
\be
 k|2a_1+(k-1)\delta_N|\leq B
\ee
with $B$ uniform. If $|\delta_N|\geq c_1/2$, the integers $k\geq1$ lie in an interval of length at most $4B/c_1$. Otherwise $|a_1|\geq c_1/2$. For $k>2B/c_1$ we must then have $(k-1)|\delta_N|\geq c_1/2$. Consequently $\delta_N\ne0$, $k|\delta_N|\geq c_1/2$ and $|k-1+2a_1/\delta_N|\leq2B/c_1$. This gives the claimed bound in both cases.
\end{proof}

For use below, write $P_i=(ST)_i$, $Q_i=P_i-2h_i$ and $E_i=Q_i-Q_{i-1}+2(\varepsilon_i+g_i-a_i)$. Thus $P_i-P_{i-1}=2a_i+E_i$. At wall $1$ put $D_i=T$ and at wall $2$ put $D_i=S$, with $D_i^-,D_i^+$ its two values. For nonzero products the following identity holds with $\epsilon_i=1,-1$ at walls $1,2$, respectively.
\be
 \log\Bigl|\frac{S_kT_0}{T_kS_0}\Bigr|
 =\sum_{i=1}^k\epsilon_i\log\Bigl|\frac{P_i}{P_{i-1}}\Bigr|
  -2\sum_{i=1}^k\epsilon_i\log\Bigl|\frac{D_i^+}{D_i^-}\Bigr|.
\ee
Indeed $|S/T|=|ST|/|T|^2$ at wall $1$ and the reciprocal identity applies at wall $2$. The second sum is bounded by a constant times the sum of the relative changes when these are uniformly smaller than one. The first sum retains the signs of the changes across successive alternations.

\subsection{Signed changes of the ratio across alternations}
\label{subsec:ratio-across}

\paragraph{A compensation across successive alternating sequences.}
For the exact reflected derivative $X$ at free times, put $x=2X^1$ and, for this calculation, keep the corrected product $(ST)^{\rreg}$ constant. Then $ST=(ST)^{\rreg}+4X_{\rm tot}+x$. For a smooth function $f$ coinciding with $\log|y|$ for $|y|\geq1$ let
\be
 F(X)=f((ST)^{\rreg}+4X_{\rm tot})-f(ST).
\ee
At wall $2$ the total component is unchanged, so the signed increment of $f(ST)$ is exactly the increment of $F$. Both are unchanged at wall $3$. At wall $1$, writing $m=(ST)^{\rreg}+4X_{\rm tot}$ and taking the incoming value of $x$, the successive arguments of $f$ in the product and in the total component are $(m+x,m+3x)$ and $(m,m+4x)$ respectively. Consequently for any sequence of exact reflections, with $\epsilon_i=1,-1,0$ on walls $1,2,3$ respectively, one has
\bel{eq:global-ratio-cubic}
\begin{aligned}
\sum_{i=1}^k\epsilon_i\big(f((ST)_i)-f((ST)_{i-1})\big) &{}= F(X_k)-F(X_0)\\
 &\quad {}+\sum_{\substack{1\leq i\leq k\\A_i=1}}\big(2(f(m_i+3x_i)-f(m_i+x_i))-f(m_i+4x_i)+f(m_i)\big).
\end{aligned}
\ee
The linear and quadratic parts in $x_i$ cancel in the last sum. In fact its summand is bounded by
\bse
\be
 C|x_i|^3\sup_{y\in[m_i,m_i+4x_i]}|f^{(3)}(y)|,
\ee
where the interval has its endpoints interchanged when $x_i<0$. If all four arguments have the same sign and lie outside $[-1,1]$, the summand equals
\be
 \log\Bigl|\frac{m_i(m_i+3x_i)^2}{(m_i+4x_i)(m_i+x_i)^2}\Bigr|,
\ee
\ese
whose numerator minus denominator is $-4x_i^3$. Thus for bounded $x_i$ the remaining cost away from bounded products is bounded by a constant times the inverse cube of the absolute value of the product. Also the boundary term $F$ is bounded independently of the length of the history when $x$ is bounded.

The signed sum on the left of~\eqref{eq:global-ratio-cubic} is invariant under the Coxeter relations of the three exact reflections. Indeed two copies of the same reflection give zero increment, while walls $1,3$ commute and wall $3$ leaves $ST$ unchanged. For the braid relation of walls $2,3$, every increment can be taken with sign $-1$ since the increments at wall $3$ vanish. The sum on either side of the braid therefore telescopes to the same difference. This calculation accounts for correlations between the alternating sequences without multiplying norms of individual reflections.

On a single exact alternation the cubic sum admits a bound independent of a transverse lower bound. Write $p_i=(ST)_i$ and $K=\max_i|g_i|$. With constant corrected product we have $p_i-p_{i-1}=2g_i$ and $g_i$ is affine in $i$. Thus the sequence $p_i$ has at most two monotone pieces. For $K$ bounded by a fixed constant, the cubic summand $\mathcal C_i$ at wall $1$ satisfies
\begin{equation*}
 |\mathcal C_i|\lesssim_f
 \frac{|g_i|^3}{(1+|p_{i-1}|)^3}
 \lesssim K^2\Bigl|\int_{p_{i-1}}^{p_i}\frac{dy}{(1+|y|)^3}\Bigr|.
\end{equation*}
Indeed $x_i=g_i$ at this wall and each of the arguments lies within $3K$ of $p_{i-1}$. On each monotone piece the integration intervals have disjoint interiors. Restricting to $|p_{i-1}|\geq H$ confines them to $|y|\geq H-2K$. Thus the absolute sum on this set is $O_f(K^2/(1+H)^2)$, including $H=0$.

The same argument accommodates errors in one alternation. Take $K=\max_i(|a_i|+|g_i|)$ bounded and $p_i-p_{i-1}=2a_i+E_i$ as above. In the first bound replace $|g_i|^3$ by $K^2(|a_i|+|g_i-a_i|)$. On a piece of constant sign of $a_i$, integrate first up to $p_{i-1}+2a_i$ and then replace this endpoint by $p_i$ at cost at most $|E_i|$. The signed integrals telescope. We obtain
\begin{equation*}
 \sum_{i:\,A_i=1}|\mathcal C_i|
 \lesssim_f K^2\Bigl(1+\sum_i |E_i|+\sum_i|g_i-a_i|\Bigr).
\end{equation*}
The constant term is charged once per alternation. An estimate over many alternations still has to account for their number.

For the actual evolution we use~\eqref{eq:global-ratio-cubic} with the current $(ST)^{\rreg}$ and $X$. Since the first derivative of $f$ is bounded, the changes of $(ST)^{\rreg}$ and the defects of the reflected derivative enter the identity with their total absolute sum. At wall $3$ this includes the change of the field $\ve_3$: the corresponding error at free times is bounded by its frame increment times the incoming $|\ve_2\vb|$, plus the rapidly decreasing reflection defect. The estimates in Step~2 of~\autoref{lem:corrected-three-variation} and the free derivative bound give a summable dyadic cost $\Obig((\log D)D^{-1/3})$. If the summability test for $(ST)^{\rreg}$ holds, these errors are summable on the full history. The errors from the variation of $D_i$ in the logarithmic identity are treated as above. Returning to the actual logarithm requires also keeping the signed increments of $\log|ST|-f(ST)$ at the small products. More precisely, suppose the selected products satisfy~\eqref{eq:elephant-product-threshold}. To apply~\eqref{eq:elephant-ratio-target} on the $j$th block we must also include $F(X_k)-F(X_0)$, the initial log ratio and the cumulative errors. Bounded $x$ controls this boundary term. If the total signed change including these terms is bounded in absolute value by $(1-\eta)\log(1+j)+C$ with $\zeta<\eta<1$, the gain $(\eta-\zeta)\log(1+j)$ absorbs the fixed constants on all sufficiently late blocks. Earlier observations require a separate check. For an observation inside the current bounce one must include the change from its entrance up to that observation. The local count of~\autoref{prop:count-small-product} alone does not give this global estimate. In~\autoref{sec:three-product} we distinguish the number of possible cancellations from the measure of the sets of initial data on which they occur.

\begin{proposition}[Logarithmic derivatives on the interval of validity of the count]\label{prop:26-count-ratio}
Consider the vacuum evolution in the billiard-time gauge in dimension $3$ under the hypotheses of~\autoref{prop:three-opposite} and~\autoref{prop:three-block-entrances} through the last observed entrance $m$. Use the alternations and the notation of~\autoref{cor:three-ratio-derivative}. From now on $g_i$ denotes the weighted derivative $U_i(E_i\log|S/T|)(l_i)$ of that corollary. One may use the directional count of~\autoref{cor:three-direction-count}. For a sufficiently small count constant and then sufficiently large $L$, one has~\eqref{eq:three-ratio-derivative} and, writing $b$ for the first index of each alternation, one has
\begin{equation*}
 \sum_{\substack{i\leq m,\ A_i=1,2\\ i\ne b}}|g_i|
 \lesssim \log l_m .
\end{equation*}
In particular one has~\eqref{eq:three-ratio-sum} and $\mathfrak D(v)\lesssim\sqrt q+\ell$ at free observations. The derivative estimates include the last entrance without requiring its exit.
\end{proposition}

\begin{proof}
\noindent{\bf 1.} \emph{The sum with alternating signs.}
Put $\psi_i=E_i\log|C_i|$ at the entrance. By~\eqref{eq:three-block-jets} and the frame bound we have $|\psi_i|\lesssim\sqrt{\widetilde t_i/L}$. On a consecutive list $p,\ldots,r$ after $b$, the preservation of the preceding coefficient and~\eqref{eq:three-ratio-recurrence} give, up to summable errors,
\begin{equation*}
 \sum_{i=p}^r\sigma_i g_i
 =U_p\psi_{p-1}-U_r\psi_r+
   \sum_{i=p}^{r-1}(U_{i+1}-U_i)\psi_i .
\end{equation*}
On each dyadic portion the variation of the decreasing speeds, including the step leaving the portion, costs at most their first value up to rapidly decreasing errors. Thus~\eqref{eq:three-scales} bounds the sum by $C/\sqrt L$ apart from the errors. The same pointwise estimate gives $|a_b|\lesssim L^{-1/2}$.

\vskip.2cm
\noindent{\bf 2.} \emph{A common direction and radius.}
We use the estimates in Steps~{\bf 1}--{\bf 4} of the proof of~\autoref{prop:three-block-entrances} with the same last entrance $m$ throughout. We freeze $X=E_m(x_*)$ in the reference frame and put $\zeta=\Omega_X^2(l_m,x_*)/(2Y(l_m,x_*))$. For $i\geq i_0$, the first entrance with $\widetilde t_{i_0}\geq L^8$, use the blocks $D\leq\widetilde t_i<2D$ and write
\begin{equation*}
 \Gamma_D=\sqrt{1+\zeta\mathcal V(D)},\qquad
 \chi_D=\min\bigl(\zeta^{-1/2},\sqrt L(D/\widetilde t_{i_0})^{\kappa/2}\bigr),
 \qquad r_D=a\chi_D/\sqrt D,\qquad
 \eta_D=(\chi_D\Gamma_D)^{-1}.
\end{equation*}
We omit the first member of the minimum if $\zeta=0$. The fixed $a>0$ is small compared with the lower bound for $\omega_i$ in~\eqref{eq:three-speed-loss}. Before $i_0$ the count~\eqref{eq:position-count} gives at most $CL^{8\delta}$ entrances, and $|g_i|\lesssim L^{-1/2}$ by~\eqref{eq:three-ratio-recurrence} and Step~{\bf 1}. Since $8\delta<1/2$, their total cost is bounded. This also treats a history ending before $i_0$.

Let $n_D$ count the entrances in the block through $m$. With the small constant $c$ of~\eqref{eq:three-local-count}, the estimates just cited give
\begin{equation*}
 n_D\eta_D\lesssim c+o_L(1),\qquad
 \Gamma_{2D}/\Gamma_D\leq1+C(c+o_L(1))^2,\qquad
 \Gamma_D\lesssim D^\delta,\qquad n_D\lesssim D^\delta .
\end{equation*}
Indeed $\chi_D^{-1}\lesssim\sqrt\zeta+D^{-\kappa/2}$, $2\delta<\kappa<1/32$, $\delta<1/100$ and $\widetilde t_{i_0}\lesssim L^{16}$. The comparison of angular coefficients in~\autoref{cor:three-direction-count} gives the same bounds for the directional count. We use the ratio of successive $\Gamma_D$ only before the final block. Empty blocks leave $\Gamma_D$ unchanged.

At $x_*$ use the finite norm
\begin{equation*}
 |f|_s=\sum_{k=0}^{p_D}\frac{s^k}{k!}|X^k f|,\qquad
 p_D=\lceil 10\log D\rceil ,
\end{equation*}
where $s$ denotes a radius in this proof only. A subscript $+$ deletes order zero. The weights defined immediately after~\eqref{eq:three-adaptive-scale} with the radii of~\eqref{eq:three-speed-loss} agree with the factorial weights through $p_D+3$ for large $L$. We take $a$ so small that these estimates hold at $16r_D$ on the block. The norm is submultiplicative. A fixed reduction of radius bounds one derivative at cost $C/r_D$ when one additional order is available.

Write $H_i=S_iT_i/4$, $P_i=\log|H_i|$ and $R_i=\log|S_i/T_i|$ at the entrances, using $S_i=S(l_i)$ and $T_i=T(l_i)$. Here $R_i$ denotes the logarithm only within this proof. By the product lower bound and the estimates for the positive orders of both logarithms in the proof of~\autoref{prop:three-block-entrances}, we have
\begin{equation*}
 |H_i^{-1}|_{8r_D}\lesssim\Gamma_D^{-1},\qquad
 |P_i|_{8r_D,+}+|R_i|_{8r_D,+}\lesssim1,\qquad
 \sqrt D\,|u_i|_{8r_D}+\chi_D|Xu_i|_{8r_D}\lesssim1 .
\end{equation*}
For the last bound we used~\eqref{eq:three-speed-split} and the estimates following it. These estimates also hold with two extra orders at a smaller fixed radius.

\vskip.2cm
\noindent{\bf 3.} \emph{The common part of the two transfers.}
For steps with both entrances in this block, the relative change of the passive coefficient in Step~{\bf 3} of~\autoref{prop:three-block-entrances} gives at walls $1,2$
\begin{equation*}
 \begin{aligned}
 P_{i+1}-P_i&=\log(1+A_i^*+\sigma_i B_i^* XR_i)+e_i,\\
 R_{i+1}-R_i&=\sigma_i\log(1+A_i^*+\sigma_i B_i^* XR_i)+e_i',\\
 A_i^*&=\frac{Xu_i-u_i XP_i/2}{2H_i},\qquad B_i^*=\frac{u_i}{4H_i}.
 \end{aligned}
\end{equation*}
The errors have norm at most $CD^{-1/16}$ at $4r_D$, also with one extra order. This includes replacing $E_i$ by $X$, since the frame difference costs $O(D^{-1/12})$ and restoring an unscaled field costs at most $C\chi_D/\sqrt L\lesssim D^{\kappa/2}$. At wall $3$ only the errors occur. Here $H_i=C_{1,i}C_{2,i}$ and $X\log|C_i|=(XP_i-\sigma_i XR_i)/2$. The estimates of Step~{\bf 2} give
\begin{equation*}
 |A_i^*|_{4r_D}+r_D^{-1}|B_i^*|_{4r_D}\lesssim_a\eta_D .
\end{equation*}
In particular the logarithms can be expanded about one. The total variation of $P_i$ in this norm, including its values, is at most $C(n_D\eta_D+n_D D^{-1/16})$. The same bound holds for the variation of $\Gamma_D/H_i$ by the relative change formula, since the sign of the product is preserved at these steps.

On each uninterrupted alternation in the block, the sums of successive norm differences of $\sqrt D\,u_i$ and $\chi_D Xu_i$ at $2r_D$ are bounded independently of its length. Indeed the incoming velocities form an affine progression as functions of the spatial variable up to the reflection and flight defects. The fixed-time reflection law preserves $\vb^1+\vb^2$. The defects are rapidly decreasing through $p_D+2$ at this radius by~\eqref{eq:auxiliary-weight-cost} and the differentiated reflection estimates used in Step~{\bf 1} of~\autoref{prop:three-initial-jets}. Even two summations cost at most $n_D^2$. More explicitly, on a list starting at $b$ the quantity $u_i-u_b-(i-b)(\vb^1+\vb^2)(l_b)$ is a sum of the defects in the update of $u$ and a double sum of those in the update of $\vb^1+\vb^2$. The same identity holds for its derivative in the fixed field $X$. The variation of an affine progression in a normed space equals the distance between its endpoints. This proves the bound, including on a truncated alternation.

It follows by the product rule for differences, reducing the radius for $XP_i$, that $\log(1+A_i^*)$ has supremum and total variation at most $C_a\eta_D$ at $2r_D$ on each such list. There are boundedly many lists by the count at wall $3$ in Step~{\bf 2} of the proof of~\autoref{cor:three-pairs}. With $b_D$ the first index in the block under consideration, set
\begin{equation*}
 F_j=\sum_{\substack{b_D\leq i<j\\ A_i=1,2}}\sigma_i\log(1+A_i^*) .
\end{equation*}
Summation by parts against the alternating signs gives $\max_j|F_j|_{2r_D}\lesssim_a\eta_D$. The variation estimate uses the full block bound on $P_i$, whereas this last estimate costs only one step.

\vskip.2cm
\noindent{\bf 4.} \emph{Transport of the derivative of the ratio.}
Put $\mathcal Y_i=R_i-F_i$. Subtracting the common part before estimating the norm gives
\begin{equation*}
 \mathcal Y_{i+1}=\mathcal Y_i+B_i XR_i+e_i',\qquad
 B_i=B_i^*\int_0^1\frac{d\tau}{1+A_i^*+\tau\sigma_i B_i^*XR_i},
 \qquad |B_i|_{r_D}\leq C_a r_D\eta_D .
\end{equation*}
At wall $3$ take $B_i=0$. Let $d_D=r_D^{-1}\sum_i|B_i|_{r_D}$, summing only over steps with both entrances in this block. Start with $s_{b_D}=r_D$ and take $s_{i+1}=s_i-|B_i|_{r_D}$. The bound $d_D\lesssim_a n_D\eta_D$ gives $d_D\leq1/10$ for small $c$ and large $L$. In particular $s_i\geq(1-d_D)r_D$. For $s'=s_{i+1}$ the binomial inequality gives
\begin{equation*}
 (s_i-s')\sum_{k=0}^{p_D-1}\frac{(s')^k}{k!}|X^{k+1}\mathcal Y_i|
 \leq |\mathcal Y_i|_{s_i,+}-|\mathcal Y_i|_{s',+}.
\end{equation*}
In the product $B_iX\mathcal Y_i$ this absorbs all orders of $X\mathcal Y_i$ below $p_D$. At order $p_D$ the bound at $2r_D$ through one additional order costs $C(p_D+1)2^{-p_D}/r_D$. Also $|XF_i|_{r_D}\lesssim_a\eta_D/r_D$. Summing the two costs with the individual factors $|B_i|_{r_D}$ and restoring $F_i$ gives
\begin{equation*}
 |R_i|_{(1-d_D)r_D,+}
 \leq |R_{b_D}|_{r_D,+}
   +C_a\bigl(\eta_D+d_D\eta_D+d_D(p_D+1)2^{-p_D}+n_DD^{-1/16}\bigr).
\end{equation*}
After multiplication by $\Gamma_D$ the contribution from $B_iXF_i$ is at most $C_a d_D/\chi_D$. For the old positive orders at the next occupied block $D'$ the factor to control is $\Gamma_{D'}r_{D'}/(\Gamma_D(1-d_D)r_D)$.

The same computation keeps track of the individual losses. Indeed $B_i^*=u_i/(4H_i)$ and the inverse in the integral defining $B_i$ has bounded norm by Step~{\bf 3}. For the steps within $D$ completed before the last observed entrance, we obtain
\begin{equation*}
 \frac{1}{r_D}\sum_i |B_i|_{r_D}
 \lesssim_a \eta_D\Bigl(M_D+
    \sum_{i:\,A_i=1,2}\sqrt D\,|u_i|_{r_D,+}\Bigr),
\end{equation*}
where $M_D$ is the mass in~\eqref{eq:lamantin-masses}. Here we used $r_D=a\chi_D/\sqrt D$ and $|H_i^{-1}|_{r_D}\lesssim\Gamma_D^{-1}$. The first term bounds the contribution of the values of the speeds at the center. The second retains all their positive orders in the frozen direction.

\vskip.2cm
\noindent{\bf 5.} \emph{Recovery on the next occupied block.}
Let $D'>D$ be the next occupied scale. The step from the last entrance of $D$ to the first of $D'$ is used just once, without any cancellation. Through $p_D$ its logarithmic change at $r_{D'}$ costs at most $C_a(\eta_D+D^{-1/16})$ by the relative transfer estimate at the next radius and $r_{D'}/r_D\leq(D/D')^{(1-\kappa)/2}$. This estimate uses the free errors at their own insertion times, as in Step~{\bf 3} of~\autoref{prop:three-block-entrances}. Above $p_D$ the new trace itself costs at most $C2^{-p_D}$ by its bound at $2r_{D'}$. No derivative above the old cutoff is transported in this comparison.

For the old positive orders the reduction of radius gains $10r_{D'}/(9r_D)$. Multiplying by $\Gamma_{D'}$ therefore gives a contraction since
\begin{equation*}
 \frac{10r_{D'}\Gamma_{D'}}{9r_D\Gamma_D}
 \leq \frac{10}{9}\,2^{-(1-\kappa)/2}
       \bigl(1+C(c+o_L(1))^2\bigr)<1 .
\end{equation*}
All additive costs after multiplication are bounded since $\Gamma_D\eta_D=1/\chi_D$ and $2\delta<1/16$. At the first block $\Gamma_D\lesssim1$ since $\zeta\lesssim L^{-1}$ and $\mathcal V(D)\lesssim L^{16\delta}$ by the initial count. Iteration proves $\Gamma_D|R_i|_{9r_D/10,+}\lesssim1$ throughout. In particular we have
\begin{equation*}
 U_i|XR_i|\lesssim\eta_D,\qquad
 U_i|(E_i-X)R_i|\lesssim D^{-1/16}.
\end{equation*}
The second estimate follows from the same frame comparison as in Step~{\bf 3}. Summing first within each block costs at most $C(n_D\eta_D+n_DD^{-1/16})\lesssim1$. There are $\Obig(\log l_m)$ occupied scales. Since the lists in~\eqref{eq:three-ratio-sum} are disjoint, the sum of the absolute values over all indices bounds the sum over the lists. This proves~\eqref{eq:three-ratio-sum}, and Step~{\bf 1} gives~\eqref{eq:three-ratio-derivative}. We may now apply~\autoref{cor:three-ratio-derivative}.
\end{proof}

\begin{proposition}[Absolute sum of the cubic defects up to the first stop]
\label{prop:26-projected}
In dimension $3$ let $1<s_{\rm seed}<s<2$ and $\beta>2$. Take the projected vacuum data of~\autoref{prop:lamantin-direction} below with~\eqref{eq:lamantin-preparation} and the centers of~\autoref{thm:lamantin-growing} below. With the rates of~\autoref{prop:lamantin-concentration} below, use the pointed developments on the prescribed doubled balls in the billiard-time gauge up to the first ridge or count contact $t_*$ in~\eqref{eq:lamantin-stops}. For $D=2^j$, $j\geq0$, let $n_D^*$ count the entrances with $D\leq 2+l_i<2D$ and $l_i\leq t_*$. For each last entrance $m$ freeze $X=E_m(x_*)$ as in~\autoref{prop:26-count-ratio} and denote the corresponding cubic summand in~\eqref{eq:global-ratio-cubic} by $\mathcal C_i^{(m)}$. Let $i_0$ be the first entrance with $2+l_{i_0}\geq L^8$, or $\infty$ if none is reached. Then one has
\bse
\bel{eq:26-mean-count}
 \mathbb E n_{2^j}^*\lesssim_\beta 1+\log(1+j),
\ee
\bel{eq:26-cubic-average}
 \mathbb E\sum_{\substack{i\geq i_0,\ A_i=1\\ l_i\leq t_*}}
 \ \sup_{\substack{m>i\\ l_m\leq t_*}}|\mathcal C_i^{(m)}|
 \lesssim_\beta \frac{1+\log B_L}{B_L}
                 +L^{-6}(1+\log\log L).
\ee
\ese
Empty sums and suprema are taken to be zero. Both estimates hold uniformly at each fixed center.
\end{proposition}

\begin{proof}
\noindent{\bf 1.} \emph{The distribution of the count in one time interval.}
Fix the center. For an occupied interval let $l_h$ be its first entrance. Step~{\bf 1} of~\autoref{prop:three-count-growth} and the normal speed bound give
\begin{equation*}
 n_D^*\lesssim 1+\vatot(l_h)|u_h|
       \lesssim 1+\frac{\vatot(l_h)}{\rho(l_h)} .
\end{equation*}
This estimate counts the flights between the entrances already reached. It requires no exit from the last passage. Since $\rho(l_h)^2\asymp D$, only a bounded number of radial shells $[R,2R)$ can contain this first entrance. For $r$ larger than a fixed constant, $n_D^*\geq r$ forces the normalized total component to be at least $cr$ in one of these shells.

By the stopped comparison~\eqref{eq:lamantin-phase-stopped} and the Lipschitz bound for the logarithm of the total component, the folded geodesic reaches a total component at least $cr/2$ within a bounded distance in its parameter from $\log(R/L)$. The occupation estimate~\eqref{eq:cone-occupation} and the cusp volume bound~\eqref{eq:chamber-cusp-volume} give angular measure at most $C/r$, as in Step~{\bf 3} of~\autoref{thm:lamantin-growing} below. The arc bound extends to Borel sets of directions by open covering, without normalizing the mass of the reached shell. Applying the angular estimate~\eqref{eq:lamantin-arc} separately on the possible shells gives
\begin{equation*}
 \mathbb P(n_D^*\geq r)\lesssim r^{-1}\qquad(r\geq1).
\end{equation*}
Here we used the initial mass of the paths reaching each shell. By~\autoref{cor:logarithmic-bounce-count} the tail vanishes above $C(1+j)^{1+\beta/2}$. Summing the tail proves~\eqref{eq:26-mean-count}.

\vskip.2cm
\noindent{\bf 2.} \emph{A bound independent of the last entrance.}
For each $m$ the count comparison~\eqref{eq:lamantin-count-implies} permits the directional criterion~\eqref{eq:three-direction-count} through $l_m$. The preparation of the direction gives $\sqrt{\zeta_m}\asymp B_L^{-1}$. On an occupied interval the lower bound in~\eqref{eq:lamantin-count-use} therefore gives
\begin{equation*}
 \frac{\sqrt{\zeta_m}}{\sqrt{1+\zeta_m\mathcal V(D)}}
 \lesssim (B_L^2+j)^{-1/2}.
\end{equation*}
At wall $1$ take $x_i=2X\vb^1(l_i,x_*)$ and $m_i=4H_i(x_*)-x_i$. The incoming wall form has bounded dual norm, so Step~{\bf 1} of~\autoref{prop:three-block-entrances} gives $|x_i|\lesssim\sqrt{\zeta_m}+D^{-1/4}$. Since $|4H_i(x_*)|\gtrsim\Gamma_D$, the whole Taylor interval stays at distance $\gtrsim\Gamma_D$ from zero. Thus $|f^{(3)}|\lesssim_f\Gamma_D^{-3}$ there. Applying the preceding cubic estimate before summing in $i$, we obtain for every $i_0\leq i<m$ at wall $1$ in this interval
\begin{equation*}
 |\mathcal C_i^{(m)}|\lesssim (B_L^2+j)^{-3/2}+2^{-3j/4}.
\end{equation*}
The right-hand side is independent of the choice of $m$. In particular we need no probability estimate for a direction selected using future entrances.

\vskip.2cm
\noindent{\bf 3.} \emph{Summation.}
Put $J=\lfloor 8\log_2 L\rfloor$. By Tonelli's theorem and~\eqref{eq:26-mean-count} the expectation in~\eqref{eq:26-cubic-average} is bounded by a constant times
\begin{equation*}
 \sum_{j\geq J}(1+\log(1+j))
       \bigl((B_L^2+j)^{-3/2}+2^{-3j/4}\bigr).
\end{equation*}
The geometric part costs at most $C(1+\log(1+J))2^{-3J/4}$. For the other part the indices $j\leq B_L^2$ cost at most $C(1+\log B_L)/B_L$. On $2^h B_L^2<j\leq 2^{h+1}B_L^2$ the cost is at most $C2^{-h/2}(1+\log B_L+h)/B_L$. Summation in $h\geq0$ proves the result.
\end{proof}

Put $j_{\rm in}=\lfloor\log_2(2+t_0)\rfloor$ and $D_k=2^{j_{\rm in}+k}$ for $k\geq0$. On a history reaching $D_k\leq 2+t<2D_k$, put $W_k=W(D_k,t)$ as in~\eqref{eq:lamantin-relaxed} below. Only earlier blocks enter this value. On histories stopped before reaching the block put $W_k=+\infty$ and $n_{D_k}^*=0$. Thus the lower tail below measures an event under the original law, with no division by the probability of reaching the block.

\begin{lemma}[Lower tail of the accumulated mass]
\label{lem:26-mass-tail}
For the pointed developments and the stop of~\autoref{prop:26-projected}, uniformly at every fixed center, one has
\bel{eq:26-mass-tail}
 \mathbb P(W_k\leq u)\leq C\exp(-ck/u)
 \qquad(k\geq1,\ u\geq B_L).
\ee
The same estimate holds up to the stop of~\autoref{prop:lamantin-relaxed} below under the comparison and angular estimates of that proposition.
\end{lemma}

\begin{proof}
\noindent{\bf 1.} \emph{The time available for the earlier peaks.}
Observe the first point of the interval $D_k$ on a history reaching it. Since $\rho^2\asymp 2+t$ and $2+t_0\asymp L^2$, only a bounded number of radial shells are possible. For each such shell use its direction in the common comparison~\eqref{eq:lamantin-common-phase} of~\autoref{lem:lamantin-cusp-mass} below. The final parameter is $k(\log 2)/2+O(1)$ and each full dyadic time interval has bounded parameter length. In particular any sufficiently high peak reached between a sufficiently large fixed parameter and $k(\log 2)/4$ belongs to a full earlier interval for large $k$. At the peak, $h=A$ and $Q=A$ in~\eqref{eq:lamantin-growth-lower}. Thus $M_B^{\rm int}\gtrsim A$ for that earlier interval $B$, and $W_k\gtrsim A$. This uses the comparison for the entire preceding history with the direction of the observation shell.

\vskip.2cm
\noindent{\bf 2.} \emph{A fixed number of digits.}
First use normalized angular measure at the initial point. Write $\xi$ for the forward endpoint and $a_i$ for the digits of its fractional part. Put $N=\lfloor b k\rfloor$ with $b>0$ small. By the peak time formula~\eqref{eq:lamantin-time-peak} and the recurrence for the convergent denominators, every sufficiently large digit among the first $N$ has its peak time bounded above by
\begin{equation*}
 C+\log(1+\xi^2)+2\sum_{i=1}^{N}\log(1+a_i).
\end{equation*}
The angular density in the proof of~\autoref{lem:lamantin-digits} below gives an exponentially decreasing tail for $\log(1+\xi^2)$ and a bounded density for the fractional part. Under Lebesgue probability on that fractional part, the conditional digit bound~\eqref{eq:lamantin-digit-tail} gives
\begin{equation*}
 \mathbb E\bigl((1+a_i)^{1/2}\mid\mathcal F_{i-1}\bigr)\leq C_1 .
\end{equation*}
Iteration bounds the mean of the product by $C_1^N$. Splitting the available time equally between the two random terms and applying Markov's inequality, we find that the displayed upper bound exceeds $k(\log 2)/4$ on a set of angular measure at most $Ce^{-c_1k}$ for sufficiently small $b$. We absorb bounded values of $k$ in the constant.

\vskip.2cm
\noindent{\bf 3.} \emph{Excluding a large digit.}
Outside this exceptional set, a digit $a_i>C_2u$ among the first $N$ produces a peak of height comparable to $a_i$ by~\eqref{eq:lamantin-peak}. Its time exceeds the fixed initial cutoff by~\eqref{eq:lamantin-time-peak}, since $u\geq B_L\geq L$. Step~{\bf 1} then excludes $W_k\leq u$ for $C_2$ large enough. By the lower conditional bound in~\eqref{eq:lamantin-digit-tail}, the angular measure of the remaining directions is at most $C(1-c_2/u)^N$. Applying~\eqref{eq:lamantin-arc} to these two sets in each possible radial shell proves~\eqref{eq:26-mass-tail}. The argument only uses the comparison and angular estimates through the observation.
\end{proof}

\begin{proposition}[Summation with the accumulated mass]
\label{prop:26-mass-sum}
In the setting of~\autoref{prop:26-projected}, for every fixed $p>1$ one has
\bel{eq:26-mass-sum}
 \mathbb E\sum_{k\geq0}\frac{n_{D_k}^*}{W_k^p}
 \lesssim_{\beta,p} B_L^{1-p}(1+\log B_L) .
\ee
For $\alpha>2$ one also has
\begin{equation*}
 \mathbb E\sum_{k\geq0}\frac{n_{D_k}^*}{W_k(1+\log(B_L+k))^\alpha}
 \lesssim_{\beta,\alpha}(1+\log B_L)^{2-\alpha}.
\end{equation*}
For the radius loss $\eta_D$ in Step~{\bf 2} of~\autoref{prop:26-count-ratio}, computed with the last entrance $m$, one has
\bel{eq:26-radius-square}
 \mathbb E\sup_{i_0\leq m,\ l_m\leq t_*}
 \sum_{\widetilde t_{i_0}/2<D\leq\widetilde t_m}
 n_D(l_m)\eta_D^2
 \lesssim_\beta \frac{1+\log B_L}{B_L}
                 +\frac{(1+\log L)(1+\log\log L)}{L}.
\ee
Here the sum runs over occupied dyadic scales, $n_D(l_m)$ counts only entrances through $l_m$ and an empty supremum is zero. The two estimates involving only the count and $W_k$ also hold for the count stopped as in~\autoref{prop:lamantin-relaxed} below under the comparison and angular estimates of that proposition.
\end{proposition}

Estimate~\eqref{eq:26-radius-square} controls the quadratic error in the transport of $\mathcal Y_i$ before multiplication by $\Gamma_D$. The linear loss in the original coordinate also involves derivatives of the normal speeds. The estimates in~\autoref{subsec:26-change} below concern sums along reached histories. The estimate for the weighted count alone does not justify that transport under the larger level in~\eqref{eq:lamantin-three-stops}.

\begin{proof}
\noindent{\bf 1.} \emph{Summing the lower tail.}
The mean count estimate~\eqref{eq:26-mean-count} also holds in the comparison setting of~\autoref{prop:lamantin-relaxed} below. Indeed the bound $n_D\lesssim 1+\vatot(l_h)|u_h|$ at the first entrance and the common comparison~\eqref{eq:lamantin-common-phase} give the same $C/r$ tail by the argument of Step~{\bf 1} of~\autoref{prop:26-projected}. The ridge bound and~\autoref{lem:position-growth} give $\vatot(l_h)/\rho(l_h)\lesssim (\log D)^{\beta/2}$, so the deterministic cutoff used there remains valid.

We retain the factor $1/r$ in the count estimate when the earlier mass is small. More precisely, for $r\geq1$ and $u\geq B_L$ we have
\begin{equation*}
 \mathbb P(W_k\leq u,\ n_{D_k}^*\geq r)
 \lesssim r^{-1}e^{-ck/u}.
\end{equation*}
For $k\leq B_L$ this follows from the count estimate alone. For $k>B_L$, observe the first entrance of the block. The comparison parameter is again $k(\log 2)/2+O(1)$. As in~\autoref{lem:26-mass-tail} there are boundedly many possible radial shells. It suffices to estimate angular measure in each. The ray must reach folded total component at least $cr$ in this parameter range.

Fix the integer part $m$ of $\xi$ and its first $N=\lfloor bk\rfloor$ digits. On this cylinder put $T=\log(q_N^2(1+m^2))$. For small fixed $b$, the cylinders with $T>k(\log 2)/8$ have total angular measure $O(e^{-c_1 k})$ by the exponential moment argument of Step~{\bf 2} of~\autoref{lem:26-mass-tail}. This error is admissible since $r$ is bounded by a fixed power of $1+k$ on the event in question. On every other cylinder the large peaks among the first $N$ occur before $k(\log 2)/4$ by~\eqref{eq:lamantin-time-peak} and $q_N\geq a_i q_{i-1}$ for $i\leq N$. Thus only cylinders with $\max_{i\leq N}a_i\leq C u$ need be considered. Their total angular measure is $O(e^{-ck/u})$.

To recover the factor $1/r$, apply the inverse continued fraction branch of this cylinder, an isometry generated by the reflections in~\eqref{eq:triangle-upper-half}. The new forward endpoint $v=[a_{N+1};a_{N+2},\ldots]$ has conditional density at most $C/v^2$ on $[1,\infty)$. Indeed the original angular density varies by a bounded factor on each unit interval, and the conditional density of $1/v$ is bounded by the distortion calculation in~\autoref{lem:lamantin-digits} below. The transformed initial point has coordinates
\begin{equation*}
 x=-q_{N-1}/q_N+O(q_N^{-2}),\qquad y\asymp e^{-T}
\end{equation*}
by the inverse branch formula in~\autoref{lem:lamantin-height} below. At time $T$ the ray lies in a fixed compact set. In fact $v-x\geq1/2$ for large $N$, so the peak radius $A$ is bounded below and its time is $T+\log A+O(1)$. The height at $T$ is comparable to one by~\eqref{eq:lamantin-peak}, and the horizontal displacement is at most $\int_0^T ye^s\,ds\lesssim1$.

From time $T$ compare with the ray from a fixed interior point to $v$. Their synchronous distance stays bounded, as is seen by sending $v$ to infinity and comparing two vertical rays. Folding does not increase distance. The logarithm of the total component is Lipschitz, so the latter ray must reach a total component at least $c'r$ in a bounded interval about $k(\log 2)/2-T$. This interval is fixed on the cylinder. Since $C/v^2$ is dominated there by a constant times the angular density at the fixed point, the occupation and cusp volume estimates~\eqref{eq:cone-occupation} and~\eqref{eq:chamber-cusp-volume} give conditional cost $C/r$. Summation over the cylinders and the angular domination~\eqref{eq:lamantin-arc} prove the joint bound. The conditioning here was only for angular measure on the comparison rays.

For every $p>0$, summing over the integer levels of the count up to the deterministic cutoff and integrating the joint bound give
\begin{equation*}
 \mathbb E\frac{n_{D_k}^*}{W_k^p}
 \lesssim_{\beta,p} (1+\log(B_L+k))\int_{B_L}^\infty e^{-ck/u}\frac{du}{u^{1+p}}
 \lesssim_{\beta,p}\frac{1+\log(B_L+k)}{(B_L+k)^p}.
\end{equation*}
Summing for $p>1$ proves~\eqref{eq:26-mass-sum}. At $p=1$, multiplying first by $(1+\log(B_L+k))^{-\alpha}$ proves the logarithmically weighted estimate.

\vskip.2cm
\noindent{\bf 2.} \emph{The two contributions to the radius loss.}
For each last entrance, $\sqrt{\zeta_m}\asymp B_L^{-1}$ by~\autoref{prop:lamantin-direction} below. The mass comparison~\eqref{eq:lamantin-count-compare} and the definition of $\chi_D$ give, for $D=D_k$ in the sum,
\begin{equation*}
 \eta_D^2\lesssim W_k^{-2}
       +L^{-1}(\widetilde t_{i_0}/D)^\kappa .
\end{equation*}
The first term is covered by~\eqref{eq:26-mass-sum} with $p=2$. For the second, the first occupied scale after the cutoff $L^8$ is random. We use the deterministic upper bound $\widetilde t_{i_0}\lesssim L^{16}$ from Step~{\bf 2} of~\autoref{prop:26-count-ratio}. For $D\leq C L^{16}$ the ratio is bounded by two, and there are $O(1+\log L)$ possible scales. For larger $D$ we sum a geometric series using~\eqref{eq:26-mean-count}.
Thus the expected contribution is bounded by $C L^{-1}(1+\log L)(1+\log\log L)$. Both majorants use $n_D^*$ and hold simultaneously for every $m$. This proves~\eqref{eq:26-radius-square}.
\end{proof}

\paragraph{First small exits after the count fails.}
We next separate the time of a first small exit from its probability. Use the same initial law. Count only exits actually reached through the three levels of~\eqref{eq:lamantin-three-stops}, including ties. Let $J_*$ be the dyadic index of the first exit satisfying~\eqref{eq:lamantin-small-exit}, with $J_*=\infty$ when none is observed. Choose $j_0$ as in~\autoref{prop:lamantin-level-mass} below. For every $j\geq j_0$ we have
\bel{eq:26-first-distribution}
 \mathbb P(J_*\leq j)
 \lesssim_\beta \min\Bigl(1,\frac{1+j-j_0}{B_L}\Bigr).
\ee
Indeed the uniform lower bound~\eqref{eq:lamantin-contact-time} excludes such an exit up to and including $t_*$ for large $L$. A ridge contact at $t_*$ would also stop the observation under the three tests. Thus the original count level must have been reached strictly before the selected exit. The count probability~\eqref{eq:lamantin-count-prob} with $v=2^{j+1}$ now gives~\eqref{eq:26-first-distribution}, since $2+t_0\asymp 2^{j_0}$. For $v<t_0$ the event is empty.

Whenever the regular observations of~\autoref{prop:lamantin-level-mass} below are used, let $M_j$ denote the contribution of block $j$ to~\eqref{eq:lamantin-level-mass}. Then we have
\bel{eq:26-first-equivalence}
 \mathbb P(J_*=j)\leq M_j
 =p_j+2\int_{-b_j}^{b_j}D_j(z)\,dz
 \leq 3\mathbb P(J_*=j).
\ee
Indeed off the set in~\eqref{eq:lamantin-flat}, the displacement bound~\eqref{eq:lamantin-cut-variation} gives $1/2\leq|\partial_\theta Z|/|V|\leq3/2$. Changing variables back on the assigned sets in~\eqref{eq:lamantin-multiplicity} integrates precisely this ratio against the initial law. Since $e^{-\hstop(t)}=1/(1+\log(2+t))$, each selected exit of index $j$ has $|Z|\leq b_j$. Each is assigned once. Inserting the indicator of any measurable restriction gives the same comparison on that restriction.

Consequently $\sum_jM_j\leq3$, and for $0<a<1$ we obtain
\bel{eq:26-first-weighted}
 \sum_{j\geq j_0}\frac{M_j}{(1+j)^a}\lesssim_{\beta,a} B_L^{-a}.
\ee
Indeed group $1+j-j_0$ between $2^h$ and $2^{h+1}$. By~\eqref{eq:26-first-distribution} and~\eqref{eq:26-first-equivalence} the cost is at most $C2^{-ah}\min(1,2^h/B_L)$. Summing below and above $B_L$ gives the bound. At $a=1$ the same proof gives $C(1+\log B_L)/B_L$.

The unweighted contribution through $j_0+o(B_L)$ tends to zero. At later times the bound on the full sum gives convergence for fixed $L$ but allows mass to move to indices of order $B_L$ or larger. In particular it does not establish $\mathcal P_L=o_L(1)$ in~\eqref{eq:lamantin-level-mass}.

\paragraph{A restriction on the mass at late exits.}
For observations through the three levels we use the comparison and angular estimates in the application of~\autoref{prop:lamantin-relaxed} below in~\autoref{thm:lamantin-three-stops} below. In this paragraph $W_k$ is stopped at these levels. For any $s\geq1$, outside a set of initial probability at most $Ce^{-s}$, every reached interval with $k\geq1$ satisfies
\bel{eq:26-mass-envelope}
 W_k\geq \max\Bigl(B_L,\frac{c k}{s+\log(2+\log(2+k))}\Bigr).
\ee
Indeed apply~\autoref{lem:26-mass-tail} at $k=2^h$ with $u=c'2^h/(s+2\log(2+h))$. If $u<B_L$ the exceptional set is empty. Otherwise its probability is at most $Ce^{-s}(2+h)^{-2}$ for sufficiently small $c'$. Summation in $h\geq0$ and monotonicity between consecutive powers of two prove~\eqref{eq:26-mass-envelope}.

The initial block is excluded by~\eqref{eq:lamantin-contact-time} and the count bound on the initial interval. At a finite first small exit take $k=J_*-j_{\rm in}\geq1$ and $s=\log B_L$. The total probability of exits violating~\eqref{eq:26-mass-envelope} is at most $C/B_L$. By~\eqref{eq:26-first-equivalence} their contribution to~\eqref{eq:lamantin-level-mass} is at most $3C/B_L$.

\subsection{Counts and variations at the first small exit}
\label{subsec:26-change}

We compare two initial parameters at a common corrected direction and terminal chamber. We then sum the variations of the wall coefficients on the histories reached before the stop. These estimates give sufficient conditions for detecting a first loss of a coefficient margin at a completed exit.

\begin{proposition}[Averaged comparison of exit values]
\label{prop:26-pair-cost}
In dimension three use the prepared data of~\autoref{prop:lamantin-uniform-slope} below with the choice of~\autoref{lem:lamantin-slope-secant} below, the stopped developments in the billiard-time gauge and the comparison and transfer hypotheses of~\autoref{subsec:lamantin-longitudinal} below. Use measurable first small exits. Fix the time index $j$, the radial scale $D$, the angle $\varphi$, $\eta$, the center, the noises and a matrix $U\in\mathcal U_{j,D}(\varphi)$ from~\autoref{lem:lamantin-chamber-number} below. Denote by $E$ the set of parameters $\nu$ yielding the selected exit $v$ with these indices and $U_v=U$. One may remove any measurable exceptional set of histories, of total initial mass $p_L$.

Let $\lambda>0$ be a measurable number for each such set. With $e(v)$ as in~\eqref{eq:lamantin-exit-interval} and $c_2$ as in~\eqref{eq:lamantin-slope-secant}, put
\begin{equation*}
 \begin{aligned}
 I_E&=\frac{1}{\lambda}\int_E |C^+(v)|\,d\nu,\\
 J_E&=\frac{1}{\lambda}\int_{\substack{\nu_1,\nu_2\in E\\ \nu_1<\nu_2}}
 \bigl[e(v_2)-e(v_1)-(c_2-\lambda)(\nu_2-\nu_1)\bigr]_+\,d\nu_1\,d\nu_2 .
 \end{aligned}
\end{equation*}
For a positive integer $K$ let $I_K,J_K$ be the respective integrals of these quantities with measure $d\varphi\,d\eta\,d\mu_L$ summed over $K\leq j<2K$, the possible radial scales and the indicated matrices. With $\ell_K=1+\log(1+K)$, one has
\bel{eq:26-pair-cost}
 \mathbb P(K\leq J_*<2K,\ \text{outside the exceptional set})
 \lesssim (\ell_K I_K)^{1/2}+(K\ell_K)^{2/3}J_K^{1/3}.
\ee
\end{proposition}

\begin{proof}
Compare two points in $E$. Subtracting the two exit expressions cancels $h(UN)/B_L$ even when the previous reflections differ. By the initial separation~\eqref{eq:lamantin-slope-secant} we obtain
\begin{equation*}
 \lambda(\nu_2-\nu_1)
 \leq C\frac{|C^+(v_1)|+|C^+(v_2)|}{1+j}
 +\bigl[e(v_2)-e(v_1)-(c_2-\lambda)(\nu_2-\nu_1)\bigr]_+ .
\end{equation*}
Let $m_E$ be the length of $E$. The integral of $\nu_2-\nu_1$ over ordered pairs in $E$ is at least $m_E^3/6$. Indeed $F(x)=|E\cap(-\infty,x]|$ sends Lebesgue measure on $E$ to Lebesgue measure on $[0,m_E]$ and $F(\nu_2)-F(\nu_1)\leq\nu_2-\nu_1$. Integration gives $m_E^3\lesssim m_E I_E/(1+j)+J_E$. Separating the two terms yields
\begin{equation*}
 m_E\lesssim (I_E/K)^{1/2}+J_E^{1/3}.
\end{equation*}
By the joint density estimate of~\autoref{prop:lamantin-uniform-slope} below it suffices to integrate these lengths. The measure of the indices in this integral is $O(K\ell_K)$ by~\eqref{eq:lamantin-chamber-number} and the bounded number of radial scales for each $j$. Applying H\"older's inequality to the two terms proves~\eqref{eq:26-pair-cost}.
\end{proof}

\begin{corollary}[A simultaneous bound for the sums of absolute values]
\label{cor:26-prefix}
Use the law and either stopped comparison of~\autoref{prop:26-mass-sum} in dimension three. Fix $0<\alpha<1$. Outside a set of initial probability at most $C_\alpha B_L^{\alpha-1}(1+\log B_L)$, for every integer $K\geq0$ one has
\bel{eq:26-prefix}
 \sum_{k=0}^K\frac{(1+k)^\alpha n_{D_k}^*}{W_k}\leq1+K .
\ee
\end{corollary}

\begin{proof}
Step~{\bf 1} of~\autoref{prop:26-mass-sum} with $p=1$ gives
\begin{equation*}
 \mathbb E\sum_{k\geq0}\frac{(1+k)^{\alpha-1}n_{D_k}^*}{W_k}
 \lesssim\sum_{k\geq0}\frac{(1+k)^{\alpha-1}(1+\log(B_L+k))}{B_L+k}
 \lesssim_\alpha B_L^{\alpha-1}(1+\log B_L).
\end{equation*}
For the last inequality we split at $B_L$ and sum on successive doubled intervals above $B_L$. Markov's inequality at level one gives the exceptional probability. Elsewhere multiplying each partial sum by $1+K$ gives~\eqref{eq:26-prefix}.
\end{proof}

\paragraph{Application to the second test.}
For the prepared data, use the cutoff and the radii of Step~{\bf 2} of~\autoref{prop:26-count-ratio} whenever the bound $\widetilde t_{i_0}\lesssim L^{16}$ and the comparison $\sqrt\zeta\asymp B_L^{-1}$ are available. Then $\eta_{D_k}\lesssim W_k^{-1}+D_k^{-\kappa/2}$ since $8\kappa<1/2$. Suppose the earlier contribution is bounded as in that step. To obtain~\eqref{eq:three-ratio-sum} outside the exceptional set of~\autoref{cor:26-prefix}, it suffices to prove, for $i\geq i_0$ after the first entrance of its alternation,
\bel{eq:26-prefix-test}
 |g_i|\lesssim (1+k)^\alpha(\eta_{D_k}+D_k^{-1/16})
 \qquad(D_k\leq\widetilde t_i<2D_k).
\ee
Indeed the two negative powers of $D_k$ give a bounded total by the logarithmic count. For the other term~\eqref{eq:26-prefix} gives $O(1+K)$ through block $D_K$, hence $O(\log l_m)$ through the last entrance $m$. This controls every family of disjoint lists. A fixed power of $1+\log(1+\log D_k)$ in place of $(1+k)^\alpha$ also suffices by the same argument with the weight $(1+\log(B_L+k))^b$ for any fixed $b\geq0$. Indeed the corresponding expectation after division by $1+k$ is at most $C_b(1+\log B_L)^{b+2}/B_L$. Neither calculation supplies the derivative estimate~\eqref{eq:26-prefix-test} or the signed estimate~\eqref{eq:three-ratio-derivative}.

\begin{proposition}[Separate estimates from variation within alternations]
\label{prop:26-variation}
In dimension three consider the vacuum evolution in the billiard-time gauge up to a free time $v$ under the hypotheses of~\autoref{prop:three-cross-ratio} and~\autoref{prop:three-signed-increments}, including the bounds on both traces at the completed passages and the summability of the algebraic errors. Put $\ell=\log v$ and let $N$ be the total number of retained reflections in~\eqref{eq:three-opposite}. For each alternation $I$ starting at $b$ put
\begin{equation*}
 G_I=\sum_{i\in I,\ i>b}|g_i|,\qquad
 P_I=U_b|L_{ab}|
\end{equation*}
where $a$ precedes the visit to wall $3$ just before $b$ and $L_{ab}$ is given by~\eqref{eq:three-cross-ratio}. Set $P_I=0$ on the initial segment treated separately in~\autoref{prop:three-cross-ratio}. Then one has
\bel{eq:26-variation}
 \begin{aligned}
 &\sup_{\substack{w\leq v\\w\ {\rm free}}}
       \bigl(\|S(w)\|_\infty+\|T(w)\|_\infty\bigr)\\
 &\quad\lesssim \ell(1+N)^{1/4}
 \Bigl(\sqrt{1+N}\bigl(1+\max_I(G_I+P_I)\bigr)+\sum_I(G_I+P_I)\Bigr).
 \end{aligned}
\ee
An empty maximum is taken to be zero.
\end{proposition}

\begin{proof}
\noindent{\bf 1.} \emph{The variation of the scaled derivatives.}
On each alternation put $r_i^*=U_i/U_{i-1}$ for $i>b$. Up to the absolutely summable errors of~\eqref{eq:three-ratio-recurrence}, we have $0\leq r_i^*\leq1$ and obtain
\begin{equation*}
 |a_i-a_{i-1}|\leq (1-r_i^*)|a_{i-1}|+|g_i|
 \leq |a_{i-1}|-|a_i|+2|g_i| .
\end{equation*}
Thus the variation within $I$ is at most $|a_b|+2G_I$ up to the same errors. The last step in the proof of~\autoref{prop:three-cross-ratio} gives both a maximum and a sum bound for the initial values. Using the recurrence once more we obtain
\begin{equation*}
 \max_i |a_i|\lesssim 1+\max_I(G_I+P_I),\qquad
 \sum_I\Bigl(|a_b|+\sum_{i\in I,\ i>b}|a_i-a_{i-1}|\Bigr)
 \lesssim 1+\sum_I(G_I+P_I).
\end{equation*}

\vskip.2cm
\noindent{\bf 2.} \emph{The cost of cutting a list.}
Set $k_*=\lceil\sqrt{1+N}\rceil$. Split any family of at most $k_*$ disjoint lists at the boundaries of the alternations. On each resulting piece the alternating sum of $a_i$ is bounded by the absolute value at its first index plus the variation on the piece, by summation by parts. At most $k_*$ first indices come from the original lists. All additional first indices are distinct starts of alternations. The variations are counted at most once. Replacing $\Delta_i(ST)^{\rreg}$ by $2a_i$ costs a bounded total by~\eqref{eq:three-signed-increments}. Thus the quantity in~\eqref{eq:three-opposite} with $k_*$ in place of $k$ is bounded by the expression in parentheses in~\eqref{eq:26-variation}. The proof of~\autoref{prop:three-opposite} applies with this smaller integer. Indeed the only grouping of singleton lists uses $N\leq k_*^2$, the subdivision by variation then uses $O(k_*)$ pieces, and the final square root costs $k_*^{1/2}$. This proves~\eqref{eq:26-variation}.
\end{proof}

\paragraph{A sufficient estimate under the enlarged count.}
Fix $0<\alpha<1/2$ and $0<\delta_2<1-2\alpha$. Use the stopped comparison of~\autoref{cor:26-prefix}, the logarithmic ridge bound, and $\mathcal N_\gamma\leq\epsilon$ with fixed $\gamma\geq0$. Outside a set of initial probability $o_L(1)$ the following implication holds simultaneously at all reached free times satisfying the hypotheses of~\autoref{prop:26-variation}. Suppose we have~\eqref{eq:26-prefix-test} with the early bounds specified there and that $\max_I P_I\lesssim1$. Then we obtain
\bel{eq:26-free-conditional}
 \sup_{\substack{w\leq v\\w\ {\rm free}}}
       \bigl(\|S(w)\|_\infty+\|T(w)\|_\infty\bigr)
 \lesssim \ell^2(1+N)^{1/4}.
\ee

Indeed~\eqref{eq:26-mean-count} and its extension in~\autoref{prop:26-mass-sum} bound the expected number of entrances through time index $2M$ by $CM(1+\log M)$ for $M\geq\max(1,j_{\rm in}/2)$. Markov's inequality at level $M^{1+\delta_2}$, summed over these dyadic $M$, excludes mass at most $C_{\delta_2}(1+\log j_{\rm in})j_{\rm in}^{-\delta_2}$. Hence $1+N\lesssim\ell^{1+\delta_2}$ at every reached time on the remaining histories. By~\eqref{eq:26-prefix} and the bound on visits to wall $3$ in Step~{\bf 2} of the proof of~\autoref{cor:three-pairs}, we have $\sum_I(G_I+P_I)\lesssim\ell$ after removing the exceptional set of~\autoref{cor:26-prefix}.

For a single alternation, the lower speed bound~\eqref{eq:three-log-speed} and the decay estimate~\eqref{eq:three-scales} imply, on every scale $D$ it meets,
\begin{equation*}
 \ell^{-3\beta/2}\lesssim
 \frac{\sqrt{D/D_*}}{1+D/D_*}.
\end{equation*}
Thus it meets $O(1+\log\ell)$ scales. On each scale $D=D_k$ the count comparison~\eqref{eq:lamantin-count-compare} gives $n_D/W_k\lesssim1+F_\gamma(D)$. Applying~\eqref{eq:26-prefix-test} there and summing the negative powers of $D$ as before gives $\max_I G_I\lesssim1+\ell^\alpha(1+\log\ell)^{1+\gamma}$. Since $\alpha+(1+\delta_2)/2<1$, both terms in parentheses in~\eqref{eq:26-variation} are $O(\ell)$. This proves~\eqref{eq:26-free-conditional}. The argument estimates the coefficients at free times on the observed histories. It does not provide continuation on a neighboring family of comparison paths.

\begin{lemma}[Sums of fractional powers of the count]
\label{lem:26-fractional-count}
In dimension three use the comparison for the full preceding history in~\autoref{lem:lamantin-cusp-mass} below, the count comparison~\eqref{eq:lamantin-count-compare} and the angular domination~\eqref{eq:lamantin-arc} on the reached shells, as in~\autoref{lem:26-mass-tail}. Fix $0<\lambda<1/2$ and $2<p<\min(3,1/\lambda)$. Outside a set of initial probability $O_{\lambda,p}(j_{\rm in}^{1-p/2})$, for every reached observation $v$ one has
\bel{eq:26-fractional-count}
 \sum_{B\leq 2+v} n_B(v)^\lambda\lesssim_{\lambda,p} \log v.
\ee
\end{lemma}

\begin{proof}
\noindent{\bf 1.} \emph{The cost of a single chart.}
Fix a time index $j\geq j_{\rm in}$ and consider any observation with $2^j\leq2+v<2^{j+1}$. On one of the boundedly many possible radial shells use the comparison direction at that shell for the entire history through $v$. With endpoint $\xi=[m;a_1,a_2,\ldots]$ we have
\begin{equation*}
 \sum_{B\leq 2+v}n_B(v)^\lambda
 \lesssim_\lambda 1+j+|m|^\lambda+\sum_{i\leq C(1+j)}a_i^\lambda .
\end{equation*}
Indeed intervals of bounded height cost $O(1)$ each. In a high chart of peak $A$, the count is bounded by $C(1+h^2/A)$ by~\eqref{eq:lamantin-growth-upper} and~\eqref{eq:lamantin-count-compare}. By~\eqref{eq:lamantin-peak} the sum of $(h^2/A)^\lambda$ is at most $C_\lambda A^\lambda$ on both sides of the peak, since the parameter lengths of full intervals are bounded below. The two end intervals satisfy the same upper estimate. In the initial chart a high forward visit requires a peak of size $O(1+|m|)$. For the other charts~\autoref{lem:lamantin-height} below gives $A\asymp a_i$ and $i\leq C(1+j)$ by the bound on the final parameter. Rational endpoints have zero angular measure.

\vskip.2cm
\noindent{\bf 2.} \emph{A summable bound for the angular measure.}
By the angular density in~\autoref{lem:lamantin-digits} below, $|m|^\lambda$ has bounded $p$-th moment and the fractional part of $\xi$ has bounded density. For that fractional part use Lebesgue probability on $(0,1)$, with $\mathcal F_i$ generated by the first $i$ digits. By~\eqref{eq:lamantin-digit-tail} the conditional $p$-th moments of $a_i^\lambda$ given $\mathcal F_{i-1}$ are bounded. Put $X_i=a_i^\lambda-\mathbb E(a_i^\lambda\mid\mathcal F_{i-1})$ and $S_n^*=\sum_{i\leq n} X_i$. Orthogonality gives $\mathbb E|S_n^*|^2\lesssim n$. For real $x,y$, Taylor's formula gives
\begin{equation*}
 |x+y|^p\leq |x|^p+p|x|^{p-2}xy+
 C_p\bigl(|x|^{p-2}y^2+|y|^p\bigr).
\end{equation*}
Apply this with $x=S_{i-1}^*$ and $y=X_i$. The linear term vanishes after conditioning, and the expected increase is at most $C_p(1+i^{(p-2)/2})$ by the second moment bound. Thus $\mathbb E|S_n^*|^p\lesssim_p n^{p/2}$. The conditional means removed from the digits cost $O(n)$ in total. Consequently the set of angles for which the majorant in Step~{\bf 1} exceeds a sufficiently large multiple of $1+j$ has measure $O((1+j)^{-p/2})$.

For each possible radial shell this bad set depends only on the comparison direction and $j$. It covers a violation at any time in the interval, including a partial last passage. Apply~\eqref{eq:lamantin-arc} to the histories reaching that shell and sum over $j\geq j_{\rm in}$. This proves~\eqref{eq:26-fractional-count} without conditioning on survival.
\end{proof}

\paragraph{Application to the returns.}
In~\autoref{prop:26-variation}, suppose the count and comparison estimates of~\autoref{lem:26-fractional-count} and the speed estimates~\eqref{eq:three-scales} and~\eqref{eq:three-log-speed} hold. For fixed $0<\lambda<1/2$ it suffices for~\eqref{eq:26-free-conditional} to have the single bound
\bel{eq:26-local-variation}
 \mathcal L_B(v)\coloneqq\sum_I\Bigl(\mathbf 1_{\{b\in\mathcal J_B\}} P_I+
      \sum_{\substack{i\in I\cap\mathcal J_B\\i>b}}|g_i|\Bigr)
 \lesssim (1+n_B(v))^\lambda
\ee
on each occupied interval through the free observation $v$. Here $b$ is the first index of $I$. Indeed~\eqref{eq:26-fractional-count} bounds the total by $C\ell$. For the maximum, a single alternation meets $O(1+\log\ell)$ intervals as above. The mean count argument for~\eqref{eq:26-free-conditional} bounds the total number of entrances by $C\ell^{1+\delta_2}$ outside a set of probability $o_L(1)$, for any fixed $\delta_2>0$. Hence
\begin{equation*}
 \sqrt{1+N}\bigl(1+\max_I(G_I+P_I)\bigr)
 \lesssim (1+\log\ell)\ell^{(1+\delta_2)(1/2+\lambda)}
 \lesssim \ell
\end{equation*}
when $\delta_2$ is small enough. This proves the implication. In particular the return across wall $3$ may be included in the cost of the new interval at its actual entrance. We study this local estimate and an alternative sufficient condition in~\autoref{subsec:26-actual-product} below.

\begin{proposition}[Comparison on the set of large corrections]
\label{prop:26-large}
Use the projected law, stopped developments, angular comparison and measurable first exits of~\autoref{prop:26-pair-cost}. Put $J=\lfloor\sqrt{B_L}\rfloor$, $\ell_j=1+\log(1+j)$ and fix $b>0$. Discard the exceptional histories in~\eqref{eq:26-mass-envelope} with $s=\log B_L$. For $j\geq J$ restrict each set $E$ in~\autoref{prop:26-pair-cost} to the exits satisfying
\bel{eq:26-large}
 |h(U_vN)|\geq W_{j-j_{\rm in}}/\ell_j^b .
\ee
Write $m_E$ for the remaining length in $\nu$. For each $j$ let $\int_j$ denote integration in $d\varphi\,d\eta\,d\mu_L$ and summation over the radial scales and matrices as in~\eqref{eq:26-pair-cost}. For $0<z\leq1$ one has
\bel{eq:26-cut-length}
 \int_j\min(m_E,z)
 \lesssim_b z\Bigl(1+\log^+\frac{\ell_j^{1+b}}{(1+j)z}\Bigr).
\ee
In particular, for $\delta_1>0$, set $z_j=((1+j)\ell_j(1+\log\ell_j)^{2+\delta_1})^{-1}$. The initial probability of the retained exits is bounded by a constant times
\bel{eq:26-cut-sum}
 (1+\log\ell_J)^{-\delta_1}
 +\sum_{j\geq J}\int_j
  \mathbf 1_{\{m_E>z_j\}}
  \Bigl(\frac{I_E}{(1+j)z_j}+\frac{J_E}{z_j^2}\Bigr),
\ee
where $I_E,J_E$ are computed on the restricted sets.
\end{proposition}

The first term in~\eqref{eq:26-cut-sum} tends to zero. Controlling the remaining term requires information only on sets wider than $z_j$. In particular the matrix count alone need not be paid on the whole angular interval.

\begin{proof}
\noindent{\bf 1.} \emph{Restriction in angle.}
Since $j_{\rm in}=O(1+\log L)$ and $B_L\geq L$, we have $j-j_{\rm in}\asymp j$ in this range. By~\eqref{eq:26-mass-envelope} we have $W_{j-j_{\rm in}}\gtrsim (1+j)/\ell_j$. For a fixed admissible radial interval let $H$ now denote the greatest folded total component of the ray segment in the proof of~\autoref{lem:lamantin-chamber-number} below. The unit tangent vector estimate in~\autoref{lem:lamantin-full-source} below gives $|h(U_vN)|\leq C H$ at the exit. Consequently a nonempty restricted set requires $H\geq u_j=c(1+j)/\ell_j^{1+b}$.

At fixed angle, noises and $\eta$, the sets indexed by the matrices are disjoint in $\nu$. Indeed angular injectivity determines the remaining initial parameter and the selected exit determines a single matrix. The sum of the lengths is therefore at most one. Since the number of matrices is at most $C(1+H)$, the sum of the truncated lengths is at most
\begin{equation*}
 \mathbf 1_{\{H\geq u_j\}}\min(1,CzH)
\end{equation*}
for large $L$. By~\eqref{eq:cone-occupation} and~\eqref{eq:chamber-cusp-volume} the angular measure of $H\geq u$ is at most $C/u$ for $u\geq1$. If $u_j z\geq1$, this costs $O(z)$. Otherwise we integrate up to $1/z$ at a cost $O(z(1+\log(1/(u_jz))))$ and use the tail estimate above $1/z$. The other integrations and the bounded number of radial intervals give~\eqref{eq:26-cut-length}.

\vskip.2cm
\noindent{\bf 2.} \emph{Comparison on the remaining sets.}
At $z=z_j$ the right-hand side of~\eqref{eq:26-cut-length} is bounded by
\begin{equation*}
 \frac{C_{b,\delta_1}}{(1+j)\ell_j(1+\log\ell_j)^{1+\delta_1}} .
\end{equation*}
Summing by the integral test gives the first term of~\eqref{eq:26-cut-sum}. On $m_E>z_j$ the ordered pair estimate in the proof of~\autoref{prop:26-pair-cost} gives $m_E^3\lesssim m_E I_E/(1+j)+J_E$. Dividing by $m_E^2$ and using $m_E>z_j$ gives the integrand in the second term. The joint density bound of~\autoref{prop:lamantin-uniform-slope} below converts these lengths to initial probability.
\end{proof}

\begin{corollary}[A sufficient test at the last update]
\label{cor:26-last-update}
In dimension three, at the center of the pointed vacuum evolution in the billiard-time gauge, use the provisional hypotheses, initial margins and passage estimates of~\autoref{cor:last-shear-update} through first contact, with $\beta>2$ and $\Xi_{\vS}=\deltab\hder$. In place of the small signed sum in~\eqref{eq:three-pair-shear} and the derivative test~\eqref{eq:last-shear-test}, suppose that for some $p>2+\beta/2$ one has
\bel{eq:26-last-update}
 |W(r,x_*)|\lesssim \frac{\sqrt{2+r}}{(\log r)^p}
 \qquad\text{at every completed exit $r$ from wall $1$}.
\ee
Then one has $|C_3|\geq c_0/2$ and the detection conclusion~\eqref{eq:lamantin-small-exit} at a first contact.
\end{corollary}

\begin{proof}
\noindent{\bf 1.} \emph{Protection at wall $3$.}
Before a passage at wall $2$, use the last completed exit $r$ from wall $1$ or the initial value if there is none. By~\eqref{eq:three-transfer-table}, the changes of $W$ at walls $2,3$ and on free flights are summable errors. The function $\sqrt{2+r}/(\log r)^p$ is increasing for large $r$. Hence $|W(l_i,x_*)|\lesssim\sqrt{\widetilde t_i}/\ell_i^p$ at each entrance to wall $2$, including before the first update by the initial bounds. The change of $2C_3$ on the observed portion of that passage is $I_i(v_i)W(l_i,x_*)$ up to a rapidly decreasing error. The active margin gives $|I_i(v_i)|\lesssim\ell_i/\sqrt{\widetilde t_i}$. On $M\leq\ell_i<2M$ there are $O(M^{1+\beta/2})$ entrances by~\autoref{cor:logarithmic-bounce-count}. The total cost is at most $CM^{2+\beta/2-p}$, with strictly negative exponent. The sum over dyadic $M$ starting at scale $\log t_0$ tends to zero. At the other walls the changes of $C_3$ are summable errors. This proves the desired protection by continuity, without using the exit from the current passage.

\vskip.2cm
\noindent{\bf 2.} \emph{After the last update.}
For a free time $v$ take $r$ as above. Since $\vatot(r,x_*)\gtrsim\sqrt{2+r}$, the bound~\eqref{eq:26-last-update} gives $(\log r)|W(r,x_*)|/\vatot(r,x_*)=o_L(1)$ uniformly, also for the initial value. Step~{\bf 3} of~\autoref{cor:last-shear-update} now gives the shear estimate~\eqref{eq:last-shear-after}. The coefficient $T$ changes only by rapidly decreasing errors after its last update at wall $2$. The final passage argument in~\autoref{lem:lamantin-last-update} below applies with these two estimates and the protected coefficient at the entrance. This gives~\eqref{eq:lamantin-small-exit}.
\end{proof}

\section{Local variation and continuation on increasing intervals}\label{sec:hd-local}
\subsection{Local variation and the increments of the product at completed reflections}
\label{subsec:26-actual-product}

\begin{proposition}[Local variation under the directional count]
\label{prop:26-original-local}
In dimension three consider the prepared vacuum data of~\autoref{prop:lamantin-direction} below and the pointed evolution in the billiard-time gauge up to a free observation $v$. Use the hypotheses of~\autoref{prop:26-count-ratio} and the two traces in~\autoref{prop:three-cross-ratio}. For a sufficiently small constant in the directional count~\eqref{eq:three-direction-count} one has, uniformly in the occupied dyadic intervals,
\bel{eq:26-original-local}
 \mathcal L_B(v)\lesssim 1 .
\ee
More precisely, suppose the remaining hypotheses hold through $v$. For any fixed integer $h\geq0$, it suffices to check the count through the first entrance of an occupied block $B_0$ with a sufficiently small constant depending on $h$, provided $2+v<2^{h+1}B_0$.
\end{proposition}

\begin{proof}
\noindent{\bf 1.} \emph{The contribution on a single interval.}
Step~{\bf 5} of~\autoref{prop:26-count-ratio} gives, for the indices after the cutoff in the block $B$,
\begin{equation*}
 \sum_I\sum_{\substack{i\in I\cap\mathcal J_B\\i>b,\ i\geq i_0}}|g_i|
 \lesssim n_B\bigl(\eta_B+B^{-1/16}\bigr)\lesssim1 .
\end{equation*}
Here we use the same last entrance throughout. The contribution before $i_0$ is bounded even after summation over all blocks by Step~{\bf 2} of that proposition. At a return $c$ after a visit $j$ to wall $3$, combine~\eqref{eq:three-cross-error}, $U_c\lesssim U_{p(c)}$ and the estimate $U_i|\psi_i|\lesssim L^{-1/2}$ in Step~{\bf 1} of~\autoref{prop:26-count-ratio} to obtain
\begin{equation*}
 U_c|L_{ac}|\lesssim L^{-1/2}
       +\ell_j^2\widetilde t_j^{-1/2+\gamma_{\rm b}/4}.
\end{equation*}
Only a bounded number of returns start in $B$. Indeed at most one comes from a visit before $B$, and the visits in $B$ are bounded in number by Step~{\bf 2} of the proof of~\autoref{cor:three-pairs}. The initial segment has $P_I=0$ by convention. This proves~\eqref{eq:26-original-local}.

\vskip.2cm
\noindent{\bf 2.} \emph{A fixed number of further scales.}
Put $D_B=(B_L^2+\mathcal V(B))^{1/2}$. The preparation $\sqrt{\zeta_i}\asymp B_L^{-1}$ makes the directional quotient at entrance $i$ comparable to $n_B(l_i)/D_B$. For the full observed portion of a block, Steps~{\bf 1} and~{\bf 2} in the proof of~\autoref{prop:three-count-growth} give $n_B(v)\lesssim 1+n_{B/2}(v)$ without using the directional count. Indeed in a high visit both bounds compare the number of flights to the total position times the first incoming speed, and outside a high visit the count is bounded. The initial incomplete interval has bounded count by compactness of the prepared positions. Thus, by monotonicity of $D_B$,
\begin{equation*}
 \frac{n_B(v)}{D_B}\leq C\Bigl(B_L^{-1}+
           \frac{n_{B/2}(v)}{D_{B/2}}\Bigr).
\end{equation*}
For $B=B_0$ the preceding interval is already observed. Iterating through $2^hB_0$ costs at most $C_h(c_{\rm in}+B_L^{-1})$ if $c_{\rm in}$ is the earlier count constant. Choosing $c_{\rm in}$ first and then $L$ gives the count required in Step~{\bf 1}. This argument gives no uniform choice of $c_{\rm in}$ as $h$ tends to infinity.
\end{proof}

\paragraph{A comparison using the values of $ST$ and the speeds.}
Retain the completed reflections through $v$ as in~\eqref{eq:three-opposite}. Put
\begin{equation*}
 D_i^*=\frac{(ST)(r_i,x_*)-(ST)(l_i,x_*)}{2}.
\end{equation*}
For $i>b$ in an alternation let $p(i)=i-1$. At a return $i=c$ use $p(c)=a$ on $1,3,2$ and $2,3,1$, and $p(c)=a-1$ on $2,3,2$, as in~\eqref{eq:three-cross-error}. At starts with $P_I=0$ by the initial convention omit the comparison. If the predecessor lies outside the retained list, use its earlier trace. Write $\mathcal A_B(v)$ for the retained indices in $B$ with these comparisons and put
\bel{eq:26-discrete-variation}
 \mathcal V_B^*(v)=\sum_{i\in\mathcal A_B(v)}
 \Bigl|D_i^*-\frac{U_i}{U_{p(i)}}D_{p(i)}^*\Bigr| .
\ee
This sum is distinct from the accumulated squared speeds $\mathcal V(B)$.

\begin{proposition}[A scalar form of the local variation estimate]
\label{prop:26-raw}
Under the hypotheses of~\autoref{prop:26-variation} with the logarithmic ridge bound and the free velocity estimates used in~\autoref{lem:three-orientation}, one has
\bel{eq:26-raw}
 \bigl|\mathcal L_B(v)-\mathcal V_B^*(v)\bigr|\lesssim 1 .
\ee
Consequently~\eqref{eq:26-local-variation} is equivalent, for the same exponent, to the bound $\mathcal V_B^*(v)\lesssim(1+n_B(v))^\lambda$. No count smallness is required for this equivalence.
\end{proposition}

\begin{proof}
\noindent{\bf 1.} \emph{The corrected increments.}
Recall $a_i=U_i(E_i\log|C_i|)(l_i)$ and set $\rho_i=U_i/U_{p(i)}$ in this proof. Inside an alternation the recurrence~\eqref{eq:three-ratio-recurrence} gives $a_i-\rho_i a_{p(i)}=-\sigma_i g_i$ up to rapidly decreasing errors. At a return it is $U_cL_{ac}$ up to the summable error in~\eqref{eq:three-cross-error}. Thus $\mathcal L_B(v)$ differs from the sum of $|a_i-\rho_i a_{p(i)}|$ by $O(1)$. The weights are bounded by the decrease of the speed and the choice of $p(c)$ at a return. A given index is used at most once as an interior predecessor and once as a return predecessor. By the summability of the increments of the remainder in~\eqref{eq:three-signed-increments}, we may therefore replace every $a_i$ by $\Delta_i(ST)^{\rreg}/2$ at bounded total cost.

\vskip.2cm
\noindent{\bf 2.} \emph{Comparison of incoming speeds on one scale.}
On a portion of one alternation in $B$, write $Z=\va^1+\va^2$ and use the quantity $\Xi_i=U_i Z(l_i)+s_0 z_i(l_i)$ of~\autoref{lem:three-scales}. With $\ell_B=\log B$, the radial bounds give $\vatot\lesssim\sqrt B\,\ell_B^{\beta/2}$ and $Z\gtrsim\sqrt B\,\ell_B^{-\beta/2}$ since $\rho^2\lesssim Z\vatot$. The lower speed estimate~\eqref{eq:three-log-speed} yields $U_i Z(l_i)\gtrsim\ell_B^{-2\beta}$. On this portion $s_0\lesssim B^{-1/2}$ and $z_i(l_i)\lesssim B^{1/6}$. The displacement identity in Step~{\bf 1} of~\autoref{lem:three-scales} gives
\begin{equation*}
 |\Xi_i-U_i Z(l_i)|\lesssim B^{-1/3},\qquad
 \sum_{i,i+1\ {\rm in\ the\ portion}}|\Xi_{i+1}-\Xi_i|
       \lesssim B^{-1/2}\ell_B^{2+\beta/2}.
\end{equation*}
Indeed $|\log(U_i/|C_i|)|\lesssim\ell_B$ and the total count is $O(\ell_B^{1+\beta/2})$. Hence the values of $U_iZ(l_i)$ are comparable. The values of $Z$ are comparable as well, since $Z$ increases at speed $s_0$ up to the discarded errors and $s_0 B\lesssim Z$ at the first entrance of the portion. For its first and last indices $d,e$ we conclude that
\begin{equation*}
 \sum_{d<i\leq e}|1-\rho_i|\lesssim 1+\log(U_d/U_e)\lesssim1 ,
\end{equation*}
by the affine decrease of the speeds, with the rapid errors absorbed using their polynomial lower bound.

\vskip.2cm
\noindent{\bf 3.} \emph{Removing the velocity correction.}
Write $x_i=E_i u_i$ at fixed entrance time. At walls $1,2$ the change of $E(2\vbtot+\vb^1)$ is $x_i$ up to summable errors. Thus $D_i^*=\Delta_i(ST)^{\rreg}/2+x_i$ to the same accuracy. The values $x_i$ are bounded by~\eqref{eq:three-numerators} and form an affine progression to rapidly decreasing accuracy on the portion, as in~\autoref{lem:three-orientation}. Consequently
\begin{equation*}
 \sum_{d<i\leq e}|x_i-\rho_i x_{i-1}|
 \leq\sum_{d<i\leq e}|x_i-x_{i-1}|+
       \max_{d\leq i\leq e}|x_i|\sum_{d<i\leq e}|1-\rho_i|
 \lesssim 1 .
\end{equation*}
There are boundedly many portions, at most one interior comparison across the left endpoint of the block, and boundedly many returns by the count at wall $3$. Each of these additional comparisons costs $O(1)$ by the weight bound of Step~{\bf 1}. The reverse triangle inequality now proves~\eqref{eq:26-raw}.
\end{proof}

\begin{proposition}[A test using signed increments on one dyadic interval]
\label{prop:26-primitive}
In the setting of~\autoref{prop:three-opposite} let $N$ be the number of retained reflections through the free time $v$ and $\ell=\log v$. Let $M_B^*(v)$ be the maximum of $|\sum_{i\in I}\sigma_i D_i^*|$ over all consecutive lists $I$ of retained reflections in block $B$ through $v$, allowing intervening visits to wall $3$. An empty maximum is zero. One has
\bel{eq:26-primitive}
 \begin{aligned}
 &\sup_{\substack{w\leq v\\ w\ {\rm free}}}
       \bigl(\|S(w)\|_\infty+\|T(w)\|_\infty\bigr)\\
 &\quad\lesssim\ell(1+N)^{1/4}
 \Bigl(\sqrt{1+N}\bigl(1+\max_B M_B^*(v)\bigr)+\sum_B M_B^*(v)\Bigr).
 \end{aligned}
\ee
Under the stopped comparison and angular estimates of~\autoref{lem:26-fractional-count} and the mean count estimate~\eqref{eq:26-mean-count}, the bound~\eqref{eq:26-free-conditional} follows outside a set of initial probability $o_L(1)$ if for some fixed $0<\lambda<1/2$ one has
\bel{eq:26-primitive-test}
 M_B^*(v)\lesssim (1+n_B(v))^\lambda
\ee
on every occupied block through the observation. This implication is simultaneous over all reached free times where the stated estimates hold.
\end{proposition}

\begin{proof}
Put $k_*=\lceil\sqrt{1+N}\rceil$. By Step~{\bf 1} of~\autoref{prop:three-opposite}, replacing the corrected product by $ST$ on a family of at most $k_*$ disjoint lists costs $O(k_*)$. Split the resulting lists at dyadic boundaries only. The first piece of each list costs at most $2\max_B M_B^*(v)$. Each further piece starts at the first retained reflection in its block. Disjointness permits at most one such piece per block, even if some intermediate blocks are empty. This gives the expression in parentheses in~\eqref{eq:26-primitive} as a bound for~\eqref{eq:three-opposite} with $k_*$ in place of $k$. The grouping argument in Step~{\bf 2} of~\autoref{prop:26-variation} proves~\eqref{eq:26-primitive}.

On the set given by~\autoref{lem:26-fractional-count},~\eqref{eq:26-primitive-test} gives $\sum_B M_B^*(v)\lesssim\ell$. As in the proof of~\eqref{eq:26-free-conditional}, outside a further set of mass $o_L(1)$ the total entrance count through $v$ is at most $C\ell^{1+\delta_2}$ simultaneously at all observations. Taking $(1+\delta_2)(1/2+\lambda)<1$ bounds the other term in parentheses by $C\ell$. This proves the claimed implication.
\end{proof}

\begin{proposition}[A local criterion without absolute variation]
\label{prop:26-two-tests}
Under the hypotheses of~\autoref{prop:26-raw} define $P_B=\max_{i\in\mathcal J_B}|D_i^*|$ over retained reflections only through the observation $v$, and
\begin{equation*}
 G_B=\max_{d\leq e}\Bigl|\sum_{d<i\leq e}g_i\Bigr|,
\end{equation*}
where $d,\ldots,e$ run through consecutive retained indices of a single alternation in the block $B$. Empty maxima are zero. With constants uniform in the block, the observation and $L$, one has
\bel{eq:26-two-tests}
 1+M_B^*(v)\asymp 1+P_B+G_B .
\ee
In particular, for~\eqref{eq:26-primitive-test} it is necessary and sufficient to bound $P_B$ and $G_B$ by $C(1+n_B(v))^\lambda$ with the same exponent.
\end{proposition}

\begin{proof}
For interior comparisons on this portion put $\rho_i=U_i/U_{i-1}$ and $b_i=\sigma_iD_i^*$. Steps~{\bf 1} and~{\bf 3} of~\autoref{prop:26-raw} give
\begin{equation*}
 b_{i-1}+b_i=-g_i+\sigma_i(\rho_i-1)D_{i-1}^*+\epsilon_i,
 \qquad \sum_{d<i\leq e}|\epsilon_i|\lesssim1 .
\end{equation*}
Indeed the velocity correction is $\sigma_i(x_i-\rho_i x_{i-1})$. Step~{\bf 2} there bounds $\sum_{d<i\leq e}|1-\rho_i|$ uniformly. Summing the identity, we obtain
\bel{eq:26-sum-interior}
 \Bigl|2\sum_{d\leq i\leq e} b_i-b_d-b_e+
             \sum_{d<i\leq e}g_i\Bigr|\lesssim 1+P_B .
\ee
Since $P_B\leq M_B^*(v)$ by singleton lists, this proves one direction. For the other, split any consecutive list only at visits to wall $3$. There are boundedly many pieces by the count at wall $3$ in~\autoref{cor:three-pairs}. The first term of each piece is covered by $P_B$, including the second occurrence of wall $2$ on $2,3,2$. Applying~\eqref{eq:26-sum-interior} to every piece proves the reverse bound.
\end{proof}

\begin{lemma}[Sums of all powers strictly between zero and one]
\label{lem:26-all-powers}
In dimension three use the projected law and either stopped comparison of~\autoref{prop:26-mass-sum}, with the comparison for the entire preceding history of~\autoref{lem:26-fractional-count}. Fix $0<\lambda<1$ and $1<a<1/\lambda$. Except on a set of initial probability $O_{\lambda,a}((1+j_{\rm in})^{1-a})$, simultaneously at all reached observations $v$, one has
\bel{eq:26-all-powers}
 \sum_{B\leq 2+v} n_B(v)^\lambda
       \lesssim_{\lambda,a} \log v.
\ee
Here $B$ ranges over dyadic time scales and the count includes every reached entrance.
\end{lemma}

\begin{proof}
\noindent{\bf 1.} \emph{Truncating the actual counts.}
For each $k\geq j_{\rm in}$ the estimate at the first entrance of the interval in Step~{\bf 1} of~\autoref{prop:26-projected}, also used in~\autoref{prop:26-mass-sum}, gives
\begin{equation*}
 \mathbb P\bigl(n_{2^k}^*>(1+k)^a\bigr)\lesssim (1+k)^{-a}.
\end{equation*}
Remove the union of these events at the cost in the statement. For $2^j\leq2+v<2^{j+1}$ put $s=1+j$ and $H=s^{a\lambda}$. On every remaining history each preceding interval contributes at most $H$ to~\eqref{eq:26-all-powers}. This step uses the initial law, with the original stop on the histories.

\vskip.2cm
\noindent{\bf 2.} \emph{The deterministic cost of a chart at the later observation.}
Use the direction at the radial shell of the observation to represent the entire preceding history, as in Step~{\bf 1} of~\autoref{lem:26-fractional-count}. Write $\xi=[m;a_1,a_2,\ldots]$ and put
\begin{equation*}
 T_H(u)=\min\bigl((1+u)^\lambda,H\log(2+u)\bigr),\qquad u\geq0 .
\end{equation*}
In a chart of peak $A$, the sum of the contributions above a fixed large height is at most $C_\lambda(1+A)^\lambda$ by the geometric sum in that step. By~\eqref{eq:lamantin-peak} the parameter interval above this height has length at most $C\log(2+A)$. Thus it meets at most $C\log(2+A)$ time intervals, including both end intervals, since the full intervals have parameter lengths bounded below. Step~{\bf 1} gives the second bound $CH\log(2+A)$. In the initial chart the forward high part has the same two bounds with $1+|m|$ in place of $A$ by~\autoref{lem:lamantin-height} below. Counting the remaining intervals at bounded height, we obtain
\bel{eq:26-chart-truncated}
 \sum_{B\leq 2+v} n_B(v)^\lambda
 \lesssim_\lambda s+T_H(|m|)+\sum_{i\leq C s}T_H(a_i).
\ee
This estimate only uses the cap on actual counts. It places no cap on a digit of the final direction.

\vskip.2cm
\noindent{\bf 3.} \emph{An exponential estimate after truncation.}
Use Lebesgue probability on the fractional part of $\xi$ and let $\mathcal F_i$ record the first $i$ digits. Choose $0<\epsilon<1-\lambda$. Since $e^x-1\leq xe^x$ for $x\geq0$, we have
\begin{equation*}
 \exp\bigl(\epsilon T_H(u)/H\bigr)-1
 \leq \frac{\epsilon}{H}(1+u)^\lambda(2+u)^\epsilon .
\end{equation*}
By~\eqref{eq:lamantin-digit-tail} the conditional expectation of the right-hand side at $u=a_i$ given $\mathcal F_{i-1}$ is at most $C_\lambda/H$, taking $\epsilon=(1-\lambda)/2$. Iterating conditional expectations yields
\begin{equation*}
 \mathbb E\exp\Bigl(\frac{\epsilon}{H}\sum_{i\leq Cs}T_H(a_i)\Bigr)
 \leq \exp(C_\lambda' s/H).
\end{equation*}
Hence the sum exceeds a sufficiently large multiple of $s$ on a set of measure at most $\exp(-c_\lambda s/H)$. The angular density of the fractional part is bounded by~\autoref{lem:lamantin-digits} below. For $|m|$ its angular tail is $O(1/u)$ at $u\geq1$ by the same density formula, so the single term has the same exponential tail at this threshold. We take the union of the two angular sets.

For each possible radial shell~\eqref{eq:26-chart-truncated} puts every violation on the remaining histories in this angular set. Apply~\eqref{eq:lamantin-arc} to the original reached set on the shell. There are boundedly many shells at each $j$. Since $1-a\lambda>0$, summing $\exp(-c_\lambda(1+j)^{1-a\lambda})$ from $j_{\rm in}$ costs less than any fixed inverse power of $1+j_{\rm in}$ for large $L$. This proves~\eqref{eq:26-all-powers} without conditioning the digit law on the exclusions in Step~{\bf 1}.
\end{proof}

\begin{proposition}[A sufficient test including the square root exponent]
\label{prop:26-sublinear}
In dimension three use the projected law and the stopped estimates of~\autoref{lem:26-all-powers}, the mean count estimate~\eqref{eq:26-mean-count} and the hypotheses of~\autoref{prop:26-raw} through a free observation $v$ in the billiard-time gauge. Fix $0\leq\kappa<1/2$ and $0<\lambda<1$. Suppose that $P_B\lesssim (1+n_B(v))^\kappa$ on every occupied interval and that for each portion $I=\{d,\ldots,e\}$ in $B$ one has
\bel{eq:26-short-sum}
 \Bigl|\sum_{d<i\leq e}g_i\Bigr|
     \lesssim (1+n_B(v))^\kappa+|I|^\lambda .
\ee
Then outside a set of initial probability $o_L(1)$ one has~\eqref{eq:26-free-conditional} simultaneously at all such observations. The same conclusion holds if, in place of both conditions, one has on every portion
\bel{eq:26-short-product}
 \Bigl|\sum_{i\in I}\sigma_i D_i^*\Bigr|\lesssim |I|^\lambda .
\ee
\end{proposition}

\begin{proof}
\noindent{\bf 1.} \emph{Counting the pieces.}
Put $\ell=\log v$ and $k_*=\lceil\sqrt{1+N}\rceil$ as in~\autoref{prop:26-primitive}. In either case~\eqref{eq:26-sum-interior} or the direct hypothesis gives a bound $C((1+n_B(v))^\kappa+|I|^\lambda)$ for the signed sum on a portion. Take at most $k_*$ disjoint consecutive lists in~\eqref{eq:three-opposite}. Replacing the corrected product by the actual product costs $O(k_*)$ in total. Split first at dyadic boundaries. In each original list keep its first piece separate. Among the remaining pieces there is at most one per block, since each begins with the first retained reflection in that block. Splitting each piece at wall $3$ gives at most a fixed number of portions. On putting $\mu=\max(\lambda,\kappa)$, the remaining pieces therefore cost at most $C\sum_{B:\, n_B(v)>0}n_B(v)^\mu$.

The first pieces give at most $Ck_*$ portions of total length at most $N$. Put $N_{\rm all}=\sum_{B\leq 2+v}n_B(v)$. The block count can include other entrances besides the $N$ retained reflections. By concavity their total cost is bounded by
\begin{equation*}
 C\bigl(k_*(1+N_{\rm all})^\kappa+k_*^{1-\lambda}(1+N_{\rm all})^\lambda\bigr)
 \lesssim (1+N_{\rm all})^{\max(1/2+\kappa,(1+\lambda)/2)} .
\end{equation*}
In particular the exponent of $1+N_{\rm all}$ is strictly less than one.

\vskip.2cm
\noindent{\bf 2.} \emph{The exceptional probabilities.}
By~\autoref{lem:26-all-powers} with exponent $\mu$ the sum over blocks costs $O(\ell)$ outside a set of mass $o_L(1)$. The simultaneous Markov estimate after~\eqref{eq:26-free-conditional} gives $1+N_{\rm all}\lesssim\ell^{1+\delta_2}$ outside another such set. Choose $\delta_2>0$ so small that multiplying the exponent in Step~{\bf 1} by $1+\delta_2$ gives at most one. Thus the bound in~\eqref{eq:three-opposite} with $k_*$ in place of $k$ is $O(\ell)$. Step~{\bf 2} of~\autoref{prop:26-variation} now gives~\eqref{eq:26-free-conditional}.
\end{proof}

\begin{lemma}[First moment of the sum of inverse normal speeds]
\label{lem:26-inverse-speed}
In dimension three use the projected law and the stopped developments in the billiard-time gauge of~\autoref{prop:26-pair-cost}, with $\beta>2$. Take the common phase, free endpoint margins, speed and duration estimates of Lemmas~\ref{lem:lamantin-cusp-mass} and~\ref{lem:lamantin-common-word} below through each reached free endpoint, with angular domination~\eqref{eq:lamantin-arc} on each reached radial shell. For $k\geq j_{\rm in}$ one has
\bel{eq:26-inverse-speed}
 Q_k^*=\sum_{\substack{2^k\leq\widetilde t_i<2^{k+1}\\
                      r_i\ {\rm reached}}}
          \frac{1}{\sqrt{\widetilde t_i}\,|u_i(x_*)|},
 \qquad
 \mathbb E Q_k^*\lesssim 1+\log(1+k).
\ee
The sum includes completed reflections at all three walls, through the stop. Direct passages are omitted.
\end{lemma}

\begin{proof}
\noindent{\bf 1.} \emph{The normal component at a crossing.}
Fix the center and one possible radial shell of the exits in the interval. There are boundedly many since $d_{r_i}\asymp d_{l_i}\asymp2^{k/2}$. Use its direction $\omega_D$ for the history through each of these exits. As in the proof of~\autoref{lem:lamantin-common-word} below, the interior endpoints of each reflection determine a crossing of a face of the unfolded chamber. This argument uses a single history and no later exit. Distinct reflections of this history correspond to distinct crossings by strict increase of the parameter. Put $\Gamma(s)=P\cosh s+\omega_D\sinh s$. At the crossing $s_i$ the incoming wall form annihilates $U^{(i-1)}\Gamma(s_i)$, so
\begin{equation*}
 \bigl|w_{A_i}\cdot U^{(i-1)}\dot\Gamma(s_i)\bigr|
   =e^{s_i}|\widehat u_i|
   \asymp \sqrt{\widetilde t_i}\,|u_i(x_*)|.
\end{equation*}
Here we used~\eqref{eq:lamantin-common-crossings}--\eqref{eq:lamantin-common-speeds}, $\lambda\asymp L^{-1}$ and~\eqref{eq:three-log-speed} to absorb the errors. The left side is $\sqrt2$ times the absolute normal component of the unit tangent. The crossings have $s_i=\log(2^{k/2}/L)+O(1)$ and $s_i\geq s_0>0$ by compactness of the initial set inside the chamber.

\vskip.2cm
\noindent{\bf 2.} \emph{The integral over directions.}
The normalized position bound in the proof of~\autoref{lem:lamantin-cusp-mass} below and~\eqref{eq:lamantin-common-phase} bound the folded height at a crossing by $C(1+k)^C$. Indeed the phase interval from entrance to exit has bounded length and the logarithm of the total component is Lipschitz. Thus on each face of the initial chamber it suffices to keep a segment of length $O(1+\log(1+k))$. In the upper half plane this follows by integrating $dh/h$ on the two vertical sides above a fixed height. The rest of the boundary has bounded length.

Let $F$ be one of these segments and $gF$ a translate by the reflection group. At $q\in gF$ let $s=\operatorname{dist}_{\rm hyp}(P,q)$ and $\alpha$ be the angle between the radial geodesic and the side. Hyperbolic polar coordinates about $P$ give the change of angular variable
\begin{equation*}
 |d\omega|=\frac{|\sin\alpha|}{\sinh s}\,d\ell_{\rm hyp}(q).
\end{equation*}
Indeed the orthogonal projection of the unit tangent of the side onto the angular direction has length $|\sin\alpha|$. The radial projection is injective on the side since $P$ belongs to no mirror. Thus integration of the reciprocal normal component cancels $|\sin\alpha|$. We may sum over all translates, even if a side is counted from both chambers. With $I$ the bounded length interval of Step~{\bf 1} restricted to $s\geq s_0$, the integral is bounded by a constant times
\begin{equation*}
 \int_F\sum_g
 \frac{\mathbf 1_{\{\operatorname{dist}_{\rm hyp}(g^{-1}P,q)\in I\}}}
      {\sinh(\operatorname{dist}_{\rm hyp}(g^{-1}P,q))}
 \,d\ell_{\rm hyp}(q) .
\end{equation*}
For $b=\sup I$ there are at most $Ce^b$ contributing points $g^{-1}P$ for each $q$, by the disjoint balls argument of~\eqref{eq:folded-occupation}. Each summand costs at most $Ce^{-b}$. This bounds the integral by $C\,\operatorname{length}(F)$. Applying~\eqref{eq:lamantin-arc} to the resulting nonnegative function, first truncated and then by monotone convergence, proves~\eqref{eq:26-inverse-speed} after summing over shells and integrating in the center.
\end{proof}

\paragraph{The term containing the velocity at the last exit.}
At walls $1,2$ let $\sigma_i=(-1)^{A_i+1}$ and use $\chi_i$ of~\eqref{eq:three-source-terms}. In the expansion of $(Q/2)^2$, with $Q=(ST)^{\rreg}$, retain the quadratic terms from completed reflections at walls $1,2$. By~\eqref{eq:three-cancellations} the increment of $Q/2$ is $-u_i\chi_i$ to leading order. For $i<h$ write $\chi_i\chi_h=\sigma_i\sigma_h\chi_i^2+\chi_i(\chi_h-\sigma_i\sigma_h\chi_i)$. The contribution of the terminal velocity to the resulting square terms is
\bel{eq:26-terminal-term}
 -2\vb^1(v)\sum_{\substack{r_i\leq v\\A_i=1,2}}\sigma_i u_i\chi_i^2 .
\ee
Indeed put $p=\sum_{h>i,\,r_h\leq v,\, A_h=A_i}u_h$ and $r=\sum_{h>i,\,r_h\leq v,\, A_h=3-A_i}u_h$. The changes of $\vb^1$ over the completed reflections give $p-r=\sigma_i(\vb^1(r_i)-\vb^1(v))$ up to rapidly decreasing errors. Consequently the coefficient $u_i^2+2u_i(p-r)$ of $\chi_i^2$ equals
\begin{equation*}
 -\mathbf 1_{\{A_i=2\}}u_i(\vb^1+\vb^2)(l_i)-2\sigma_i u_i\vb^1(v)
\end{equation*}
to this accuracy. The first term is nonnegative up to the free constraint error.

\begin{proposition}[A sufficient estimate on single increments for the terminal term]
\label{prop:26-terminal}
Under~\autoref{lem:26-inverse-speed} take also the estimates of~\autoref{lem:lamantin-transport-scale} below and the transfers~\eqref{eq:three-cancellations} at the center. For $2^j\leq2+v<2^{j+1}$ put $W=W_{j-j_{\rm in}}$ as in~\eqref{eq:26-mass-envelope}. Fix $\delta>0$. Suppose that at the completed reflections at walls $1,2$ through $v$, for $2^k\leq\widetilde t_i<2^{k+1}$, the actual half increments satisfy
\bel{eq:26-single-scale}
 |D_i^*|\lesssim
 \frac{W_{k-j_{\rm in}}}{B_L\sqrt{1+k}\,(1+\log(1+k))^{1+\delta}} .
\ee
Outside a set of initial probability $o_L(1)$, simultaneously at every such free observation with $j\geq J=\lfloor\sqrt{B_L}\rfloor$, one has
\bel{eq:26-terminal-small}
 |\vb^1(v)|\sum_{\substack{r_i\leq v\\A_i=1,2}} |u_i|\chi_i^2
       =o_L(1)\, W^2/B_L^2 .
\ee
In particular this term alone cannot supply a negative contribution of order $W^2/B_L^2$ in the square of the corrected product.
\end{proposition}

\begin{proof}
\noindent{\bf 1.} \emph{The velocity correction at an incoming wall.}
With the direction of the radial shell of the corresponding crossing, at $l_i$ use the resolution along $N$ and the unfolded velocity in Step~{\bf 3} of~\autoref{lem:lamantin-transport-scale} below. The vector $U^{(i-1)}N$ is a unit tangent at the crossing point in the incoming chamber, since $N$ is perpendicular to $P$ and $\omega_D$. At that point the wall form has tangent norm $\sqrt2$. Pairing the resolution with this form, we obtain
\begin{equation*}
 |E_i u_i|\lesssim B_L^{-1}+|u_i|,
 \qquad |u_i\chi_i|\lesssim |D_i^*|+B_L^{-1}+|u_i| .
\end{equation*}
The second estimate uses~\eqref{eq:three-cancellations} and $\Delta_i(E d)=E_i u_i$ for $d=2\vbtot+\vb^1$. Rapid errors are absorbed by the lower speed bound. At the terminal time $|\vb^1(v)|\lesssim(2+v)^{-1/2}$. Indeed with $Z=\va^1+\va^2$ one has $Z\vbtot\lesssim1$, $\va^3(\vb^1+\vb^2)\lesssim1$ and $(\vb^1)^2\lesssim\vbtot(\vb^1+\vb^2)$ up to rapid errors by causality and the radial pairing, as in~\autoref{lem:three-scales}. Use $Z\va^3\gtrsim 2+v$.

\vskip.2cm
\noindent{\bf 2.} \emph{Summation under the same law.}
Set $d_k=(1+k)(1+\log(1+k))^{2+2\delta}$ in this proof. The first moment estimate~\eqref{eq:26-inverse-speed} gives
\begin{equation*}
 \mathbb E\sum_{k\geq j_{\rm in}}\frac{Q_k^*}{d_k}
 \lesssim_\delta (1+\log(1+j_{\rm in}))^{-2\delta}.
\end{equation*}
Thus the sum is $o_L(1)$ off a set of probability $o_L(1)$ by Markov's inequality. Remove also the exceptional set in~\eqref{eq:26-mass-envelope} with $s=\log B_L$. On the remaining set $d_k\lesssim W_{k-j_{\rm in}}^2$ at every reached scale. Indeed for $k\leq\sqrt{B_L}$ use $W_{k-j_{\rm in}}\geq B_L$, and thereafter use $j_{\rm in}=O(1+\log L)$ and $W_{k-j_{\rm in}}\gtrsim k/(1+\log(1+k))$.

By Step~{\bf 1}, apart from $C|\vb^1(v)|\sum_i|u_i|=o_L(1)$ by the logarithmic count and the speed bound, the left-hand side of~\eqref{eq:26-terminal-small} is at most
\begin{equation*}
 C\sum_{k=j_{\rm in}}^j 2^{-(j-k)/2}
       \frac{W_{k-j_{\rm in}}^2}{B_L^2}\frac{Q_k^*}{d_k}
 \leq C\frac{W^2}{B_L^2}\sum_{k\geq j_{\rm in}}\frac{Q_k^*}{d_k}.
\end{equation*}
Here we used the monotonicity of the preceding mass and~\eqref{eq:26-single-scale}. Since $W\geq B_L$, this proves the conclusion.
\end{proof}

\subsection{The interval determined by the incoming velocities}
We study~\eqref{eq:26-short-product} on histories stopped by the enlarged count~\eqref{eq:lamantin-relaxed}. We first locate a cut where the estimates of the original count are still available. After this cut we continue within the same alternation. We measure the loss of radius by the values of a sum of differentiated velocities. This allows the ratio of the last and first times to grow and the predicted product to decrease relative to its initial size.

Use the prepared data of~\autoref{prop:lamantin-direction} below in dimension three. Fix a sufficiently small constant $c_0>0$. Count each entrance as soon as it is reached. In the first dyadic block $B$ where the following level is reached, mark the first entrance for which
\bel{eq:26-count-cut}
 n_B\geq c_0\sqrt{B_L^2+\mathcal V(B)} .
\ee
Here $\mathcal V(B)$ uses only earlier blocks as in~\eqref{eq:three-local-count}. This is a cut in the calculation and leaves the stopping levels unchanged. We renumber from this entrance as $1$, continuing only until the next visit to wall $3$. Below we show that the marked entrance itself is at wall $1$ or $2$.

For a reached prefix $1,\ldots,m$ put $E=\ve_3(l_1)$, $D=2+l_m$, $\ell=\log l_m$ and $H_i=(ST)(l_i)/4$. Use the actual field $E$ at the first time for all the derivatives in
\bse
\bel{eq:26-window-prediction}
 k_i=B_L\Bigl(H_1(x_*)+\frac12\sum_{h<i}(Eu_h)(x_*)\Bigr),
 \qquad A=|k_1|,\qquad a=|H_1(x_*)|.
\ee
We measure the accumulated inverse sizes and the largest speed on the final scale by
\bel{eq:26-window-cost}
 \Theta_m=\sum_{i=1}^m\frac1{1+|k_i|},\qquad
 v_m=\sqrt D\max_{1\leq i\leq m}|u_i(x_*)| .
\ee
\ese
In the following estimates for this alternation put $x_i=B_L(Eu_i)(x_*)$. Thus $k_{i+1}-k_i=x_i/2$ at each completed step. This normalization includes the factor $B_L$ relative to Step~{\bf 3} of~\autoref{prop:26-raw} and uses the field at the cut. These quantities use no outgoing coefficient from the prefix. In particular $\Theta_m$ is defined even if a prediction vanishes.

\begin{proposition}[A bound on every list before loss of the directional radius]
\label{prop:26-first-window}
In dimension three consider the prepared pointed vacuum development in the billiard-time gauge with the estimates for the stopped history in~\autoref{lem:26-all-powers} and~\autoref{prop:26-raw} through the observation, with $\beta>2$ and the enlarged count~\eqref{eq:lamantin-relaxed}. There are constants $C_*>0$ and $c_*>0$ independent of $L$, the path and the count, with the following conclusions for large $L$.
\begin{enumerate}
\item Through the cut~\eqref{eq:26-count-cut}, or throughout the observation if there is no cut, the left-hand side of~\eqref{eq:26-short-product} is bounded by a constant.
\item Starting at the cut, take the longest observed prefix of this alternation before the first failure of
\bel{eq:26-window-stop}
 v_m\exp(C_* \Theta_m)\leq c_* .
\ee
On this prefix one has
\bel{eq:26-window-result}
 \max_{\substack{1\leq i\leq m\\ r_i\ {\rm reached}}}
       B_L|D_i^*|+\sum_{i=2}^m |g_i|\lesssim 1 .
\ee
Consequently the left-hand side of~\eqref{eq:26-short-product} is bounded by a constant on every portion through this prefix, including portions straddling the cut.
\end{enumerate}
The second assertion is empty if the test fails at the cut. An empty maximum is zero. In the sum of $|g_i|$ one includes the last entrance even if the corresponding reflection is unfinished.
\end{proposition}

The result is pathwise on the stated range. The endpoint~\eqref{eq:26-window-stop} is determined by the velocity data and the value of the product at the cut. We do not assume any lower bound for the product after the cut. The estimate in particular gives exponent $1/2$ on this range, since every nonempty portion has length at least one.

\begin{proof}
\noindent{\bf 1.} \emph{The data at the cut.}
Since $\sqrt{\zeta_i}\asymp B_L^{-1}$ by~\autoref{prop:lamantin-direction} below, the directional count~\eqref{eq:three-direction-count} holds through the cut by choosing $c_0$ small. The overshoot in~\eqref{eq:26-count-cut} is less than one. Thus~\eqref{eq:three-block-jets} gives $|u_i E_i\log|C_i||\lesssim L^{-1/2}$ at these entrances. Together with the bounded velocity correction and the summable errors in~\autoref{prop:26-raw} this bounds each $D_i^*$ at the reached exits. On each portion the sum of the interior $|g_i|$ is bounded by~\eqref{eq:26-original-local}. Applying~\eqref{eq:26-sum-interior} proves the first assertion.

Now suppose the cut is reached. Its block contains at least $c_0 B_L$ entrances so far. Hence wall $3$ is absent there through the cut by~\eqref{eq:lamantin-pair-count}. With $D_1=2+l_1$, the logarithmic ridge bound gives $L\leq B_L\lesssim (\log l_1)^{\beta/2}$. The comparison of~\eqref{eq:lamantin-drift} and~\eqref{eq:lamantin-count-use} at this entrance yields
\bse
\bel{eq:26-cut-scales}
 A\asymp\sqrt{B_L^2+\mathcal V(B)},\qquad
 A\gtrsim\sqrt{\log l_1},\qquad a\gtrsim1 .
\ee
On the ensuing alternation $D/D_1\lesssim\ell^C$. Indeed the normal speed lower bound~\eqref{eq:three-log-speed} and~\eqref{eq:three-scales} confine the occupied scales to within powers of $\ell$ of the same $D_*$. In particular $A,B_L,m\lesssim\ell^C$, $A\gtrsim\sqrt\ell$ and $v_m\gtrsim\ell^{-C}$. At any reached prefix satisfying~\eqref{eq:26-window-stop} put $v=v_m$, $\Theta_*=\Theta_m$ and use the normalization
\bel{eq:26-window-fields}
 \partial=\frac{B_L}{\sqrt D}E,\qquad V_i=\sqrt D\,u_i,\qquad
 K_i=B_L H_i,\qquad P_i=\log|K_i|,\qquad R_i=\log|S_i/T_i| ,
\ee
\ese
where $S_i,T_i$ are the two entrance values. We form each logarithm only after verifying that its argument is nonzero at the center.

\vskip.2cm
\noindent{\bf 2.} \emph{The orders available before propagation.}
For $p_i=4(m-i)+8$ write $[f]_{r,i}=\sum_{k=0}^{p_i}r^k|\partial^k f(x_*)|/k!$ and use $+$ to omit order zero. The orders $p_1+4$ are below the old cutoff at each passage. For a fixed sufficiently small $r_0>0$ the data satisfy
\bse
\bel{eq:26-window-in}
 [P_1]_{r_0,1,+}+a[R_1]_{r_0,1,+}\lesssim1 ,
\ee
and, for $0<r\leq r_0$, the speed estimates give
\bel{eq:26-window-speeds}
 [V_i]_{r,i}\leq v+Cr,\qquad
 |\partial V_i(x_*)|\lesssim 1,\qquad
 [\partial V_i]_{r,i,+}\lesssim r .
\ee
\ese
The speeds form an affine progression in $i$ to rapidly decreasing accuracy through $p_1+2$ orders. This follows at fixed times by the reflection of the active velocity and the preservation of $\vb^1+\vb^2$ in~\autoref{lem:st-log-actual}.

We justify the enlarged directional radius in~\eqref{eq:26-window-in}. Use the incoming estimate in Step~{\bf 2} of the proof of~\autoref{prop:lamantin-count-only} below at the first time, with time scale $D_1$, before any transfer of the new list. Since $B_L\lesssim (\log l_1)^{\beta/2}$, the radius parameter in~\eqref{eq:lamantin-change-aligned} is $B_L$ for large $L$. More explicitly the field $X$ frozen from $E(x_*)$ in the reference frame has radius at least $c B_L/\sqrt{D_1}$ by~\eqref{eq:three-speed-loss}. The other fields scaled by $\sqrt L/B_L$ have the same radius. The factorial weights are available through $p_1+4$ since this order grows at most as a fixed power of $\log D_1$. The argument of~\eqref{eq:lamantin-frame-start} gives bounded positive orders of both logarithms there after restriction, and positive orders of the frame coefficients of size $O(D_1^{-1/8})$. These initial estimates only use entrances through $l_1$. We restrict further to the smaller radius with $\sqrt D$ in the denominator.

For the gain $1/a$, use Step~{\bf 5} of~\autoref{prop:26-count-ratio} at $l_1$ with the same frozen field $X$. It gives this gain for the positive orders of the ratio logarithm through $\lceil10\log B\rceil$ by~\eqref{eq:26-cut-scales}. The tail beyond this order costs $O(2^{-10\log B})$ using the preceding full bound at twice the radius. To pass to $E$ write $E-X$ in the scaled fields. Its coefficients have norm $O(D_1^{-1/8}\ell^C)$ since their constant terms vanish. In the difference of the two $k$th powers insert $E-X$ in each of the $k$ positions. Between two fixed radii in the scaled variable, spend equal losses of radius on the $k$ derivatives. The difference costs at most $k(Ck)^kD_1^{-1/8}\ell^C$ times the positive norm of the argument, by the shift estimate~\eqref{eq:lamantin-change-shift}. Dividing by $k!$ and taking $r_0$ small makes the total negligible even after multiplication by $a$. This proves~\eqref{eq:26-window-in}.

For~\eqref{eq:26-window-speeds}, $B_L|Xu_i|$ is bounded by the angular projection~\eqref{eq:three-speed-angle} using the transported pairings of the prepared data. In this calculation one uses the direction frozen at $l_1$ throughout the alternation. The frame row is preserved at walls $1,2$ and the free errors are rapidly decreasing. For two derivatives~\eqref{eq:three-transverse-second} gives
\begin{equation*}
 \frac{B_L^2}{\sqrt D}|X^2u_i|
 \lesssim \frac{\widetilde t_i|u_i|}{\sqrt D}+D^{-1/3}\ell^C
 \lesssim 1 .
\end{equation*}
For orders $k\geq3$, the whole reflection product estimate in Step~{\bf 1} of~\autoref{prop:three-initial-jets}, used in~\eqref{eq:three-backward-velocity}, gives $|\ehat^k u_i|\lesssim\sqrt D\,\ell^{C(k+1)}$ in the range considered. Indeed the fixed Gevrey factorials through $p_1+4$ cost at most $\ell^{Ck}$. Thus the scaled orders cost at most $D^{1-k/2}\ell^{C(k+1)}$ before division by the factorial. The same replacement of $X$ by $E$ as above costs $O(D_1^{-1/8}\ell^C)$ after a fixed restriction, since the norms in the scaled fields are polynomial in $\ell$. This proves the claimed bounds, taking one further restriction for the derivative.

\vskip.2cm
\noindent{\bf 3.} \emph{The sizes predicted at the center.}
Write $q_i=|k_i|$, $q=\min_i q_i$. We first compare the numbers $1+q_i$ to avoid assuming $q>0$. By~\eqref{eq:26-window-speeds} the differences $k_{i+1}-k_i$ are bounded. The absolute difference of successive logarithms of $1+q_i$ is therefore at most $C/(1+q_i)$. Thus
\begin{equation*}
 (1+A)e^{-C \Theta_*}\leq1+q_i\leq(1+A)e^{C \Theta_*}.
\end{equation*}
Since $v\gtrsim\ell^{-C}$, the test~\eqref{eq:26-window-stop} gives $\Theta_*\leq C\log\ell/C_*$. By~\eqref{eq:26-cut-scales}, on choosing $C_*$ large we obtain
\bel{eq:26-window-range}
 q\gtrsim\ell^{1/4},\qquad \frac{A}{q}+\frac{m}{q}\lesssim e^{C \Theta_*},
 \qquad \sum_{i=1}^m q_i^{-1}\leq 2\Theta_* .
\ee
Indeed $m\leq \Theta_*\max_i(1+q_i)$. All constants in the exponents on the right are independent of $C_*$. In particular the predictions cannot change sign on this prefix.

\vskip.2cm
\noindent{\bf 4.} \emph{The radius and the actual product.}
Fix $M$ sufficiently large. Starting with $s_1$ a sufficiently small fixed fraction of $r_0$, take
\bse
\bel{eq:26-window-radii}
 s_i-s_{i+1}=M(v+s_{i+1})/q_i,\qquad
 s_i+v=(s_1+v)\prod_{h<i}(1+M/q_h)^{-1}.
\ee
By~\eqref{eq:26-window-range} and the test, $s_m\geq(s_1/2)e^{-2M\Theta_*}$ and $v\leq s_m/16$ upon taking $C_*$ large and $c_*$ small after fixing $M,s_1$. With $G_i=\log|C_i|$ we use the transfer at the completed passages $i<m$ in the form
\bel{eq:26-window-step}
 \begin{aligned}
 2(K_{i+1}-K_i)&=\partial V_i-V_i\partial G_i+e_i,\\
 R_{i+1}-R_i&=\sigma_i(P_{i+1}-P_i)+e_i',
 \qquad 2\partial G_i=\partial P_i-\sigma_i\partial R_i .
 \end{aligned}
\ee
\ese
The second line is used only after establishing the next product bound. The error $e_i'$ is rapidly decreasing and $[e_i]_{s_{i+1},i+1}\lesssim D^{-1/4}$ while the positive orders of $P_i,R_i$ at $s_i$ are bounded by one and the preceding estimates hold.

To see this last assertion, use~\eqref{eq:three-transfer-table} at the actual times. The active inverse costs at most $C\ell$ by the individual margin and expansion of the exponential of the positive orders of $-G_i$. Thus $u_i/C_i$ costs at most $D^{-1/2}\ell^C$. The algebraic coefficients in~\eqref{eq:three-source-terms} start with norms at most $\ell^C$ by~\eqref{eq:lamantin-frame-start}. The components $\vT^2{}_{13}$ and $\vT_3$ are preserved to rapid accuracy, and the change in $\vT^1{}_{13}-\vT^2{}_{23}$ costs at most $2|u_i/C_i|$ times the size of $\vT^2{}_{13}$ up to the same errors. This proves the claimed error estimate after multiplication by $B_L$. The reflection errors, the free errors and the replacement of the preserved row by $E$ remain rapidly decreasing by the proof of~\autoref{lem:st-log-actual}. Indeed $\widetilde t_i\geq D/\ell^C$ and the cost $\exp(C(p_1+4)\ell)$ for the change of weights is absorbed at the switching level. The four orders between successive truncations cover the derivative in the transfer and the errors. This argument uses only the one directional derivative in the product formula.

We prove simultaneously that $|K_i(x_*)-k_i|\leq q/4$ and
\begin{equation*}
 Z_i=[P_i]_{s_i,i,+}+[R_i]_{s_i,i,+}\leq 1/2 .
\end{equation*}
The initial bounds follow from~\eqref{eq:26-window-in} by restriction. Given these bounds through $i$, evaluating the first line of~\eqref{eq:26-window-step} at zero gives
\begin{equation*}
 |K_{i+1}(x_*)-k_{i+1}|\leq C m(v/s_m+D^{-1/4})\leq q/4
\end{equation*}
by~\eqref{eq:26-window-range} and~\eqref{eq:26-window-stop}. In particular the next two logarithms exist at the center.

Let $\bar Z_i$ be $Z_i$ restricted to $s_{i+1},p_{i+1}$ and put $s=s_{i+1}$. The one variable shift and the restriction of the positive orders give
\begin{equation*}
 (s_i-s)[\partial G_i]_{s,i+1}\leq Z_i-\bar Z_i,\qquad
 (s_i-s)\bar Z_i\leq s(Z_i-\bar Z_i).
\end{equation*}
These follow term by term from $k s^{k-1}(s_i-s)\leq s_i^k-s^k$. The reciprocal of $K_i$ costs $C/q_i$ and its positive orders at $s$ cost $C\bar Z_i/q_i$. Thus the full norm of $(K_{i+1}-K_i)/K_i$ there is at most $C/q_i+C(Z_i-\bar Z_i)/M<1/2$. Expanding its logarithm and using the second line of~\eqref{eq:26-window-step} yields
\bel{eq:26-window-positive}
 Z_{i+1}\leq\bar Z_i+
 \frac C{q_i}\Bigl(s+\bar Z_i+
       \frac{v+s}{s_i-s}(Z_i-\bar Z_i)\Bigr)+C D^{-1/4}.
\ee
Here the term $s$ comes from the positive orders of $\partial V_i$. For large $M$ the two terms containing $\bar Z_i$ and $Z_i-\bar Z_i$ inside the parentheses together cost at most $(Z_i-\bar Z_i)/2$ after multiplication. Also $\sum_{i<m}s_{i+1}/q_i\leq s_1/M$. This proves the induction after decreasing $s_1$ and increasing $L$. At every reached exit, including the last if available, the first transfer with the exit value in place of the next entrance gives $B_L|D_i^*|\lesssim 1+v/s_m\lesssim1$. This last estimate requires no logarithm at the exit.

\vskip.2cm
\noindent{\bf 5.} \emph{The alternating part of the transfer.}
The bound for $Z_i$ alone would lose the factor $a$ in the estimate of the ratio. To preserve it, work first at radii $s_i/2$. On this smaller radius the change of $K_i$ costs $O(1)$ through $p_{i+1}$ since $v\leq s_i$ and the derivative of $G_i$ costs $O(1/s_i)$. The logarithmic change therefore costs $O(1/q_i)$. Expanding to first order we obtain, for $i<m$,
\bse
\bel{eq:26-window-split}
 \begin{aligned}
 R_{i+1}-R_i
   &=\sigma_i Z_i^\circ+\frac{V_i}{4K_i}\partial R_i+\mathcal B_i,\qquad
 Z_i^\circ=\frac{\partial V_i-V_i\partial P_i/2}{2K_i},\\
 [\mathcal B_i]_{s_i/2,i+1}&\lesssim q_i^{-2}+D^{-1/4}.
 \end{aligned}
\ee
For $F_i=\sum_{h<i}\sigma_h Z_h^\circ$, we claim
\bel{eq:26-window-alternating}
 [F_i]_{s_i/4,i}\lesssim\frac{1+\Theta_*}{q}.
\ee
\ese
Indeed $Z_h^\circ$ costs $C/q_h$ there. For $h+1<i$ the affine progression and~\eqref{eq:26-window-speeds} at its two ends give, at radius $s_{h+1}/4$ through order $p_i$,
\begin{equation*}
 [V_{h+1}-V_h]_{s_{h+1}/4,i}\lesssim s_{h+1}/m,\qquad
 [\partial(V_{h+1}-V_h)]_{s_{h+1}/4,i}\lesssim 1/m .
\end{equation*}
For the end comparison one uses the velocity bounds through $p_1+2$ at both ends, as justified in Step~{\bf 2}. The differentiated difference $P_{h+1}-P_h$ costs $C/(q_h s_{h+1})$ after restricting the preceding half radius. The change of $1/K_h$ costs $C/q_h^2$ since $q_{h+1}\asymp q_h$. Hence
\begin{equation*}
 [Z_{h+1}^\circ-Z_h^\circ]_{s_i/4,i}
       \lesssim (m q_h)^{-1}+q_h^{-2}.
\end{equation*}
Pairing the alternating terms and bounding a possible unpaired term proves~\eqref{eq:26-window-alternating}. The estimate uses no difference beyond the observed prefix.

\vskip.2cm
\noindent{\bf 6.} \emph{Transport of the smaller initial norm.}
Set $Y_i=R_i-R_1(x_*)-F_i$ and $w_i=s_i/8$. The update of $Y_i$ in~\eqref{eq:26-window-split} contains $V_i\partial Y_i/(4K_i)$. At $w_{i+1}$ the multiplier costs at most $C(v+w_{i+1})/q_i\leq w_i-w_{i+1}$ for $M$ sufficiently large. The shift inequality of Step~{\bf 4} therefore absorbs this term in the decrease of the norm of $Y_i$. The derivative of $F_i$ costs $C(1+\Theta_*)/(qs_i)$ at $w_{i+1}$ by~\eqref{eq:26-window-alternating}. We conclude that
\begin{equation*}
 [Y_{i+1}]_{w_{i+1},i+1}\leq [Y_i]_{w_i,i}
   +C\Bigl(\frac{1+\Theta_*}{q q_i}+\frac{1}{q_i^2}+D^{-1/4}\Bigr).
\end{equation*}
Adding back $F_i$ and using~\eqref{eq:26-window-in} gives
\bel{eq:26-window-ratio}
 [R_i]_{w_i,i,+}\lesssim \frac1a+\frac{(1+\Theta_*)^2}{q}.
\ee
At the center $|g_i|=|u_i E_i R_i|$ for $i\geq2$. Restoring the physical derivative costs $\sqrt D/B_L$, and $E_i-E$ gives a rapidly decreasing error. Hence
\begin{equation*}
 \sum_{i=2}^m |g_i|
 \lesssim \frac{mv}{B_L s_m}
       \Bigl(\frac1a+\frac{(1+\Theta_*)^2}{q}\Bigr)+O(D^{-1/8})
 \lesssim v e^{C \Theta_*}+O(D^{-1/8}) .
\end{equation*}
Here we used $aB_L=A$ and~\eqref{eq:26-window-range}. Choosing $C_*$ larger than the fixed exponents in the proof yields~\eqref{eq:26-window-result}. On a portion after the cut,~\eqref{eq:26-sum-interior} uses only the maximum of the single increments on that portion, as its proof shows. It therefore gives the stated bound. Splitting once at the cut proves the result on a portion meeting both ranges.
\end{proof}

\begin{corollary}[Continuation from the first marked entrance]
\label{cor:26-ascent}
In the setting of~\autoref{prop:26-first-window}, there are fixed $c,\eta,\delta>0$ with the following properties. From the first cut~\eqref{eq:26-count-cut} one has a uniform bound in~\eqref{eq:26-short-product} through the next $\lfloor cA\rfloor$ observed entrances, counting the cut itself.

For $v_1\leq\delta$ one has $x_1\ne0$. Within the same alternation the estimate~\eqref{eq:26-window-result} holds on every reached prefix of length
\bel{eq:26-ascent-length}
 m\leq A v_1^{-\eta}
\ee
if $k_1 x_1>0$. If $k_1 x_1<0$, the same conclusion holds up to this length or until just before the first index $i$ with
\bel{eq:26-ascent-end}
 \operatorname{sgn}(k_1) k_i<A v_1^\eta ,
\ee
whichever comes first. On all these portions one may therefore take $\lambda=1/2$ in~\eqref{eq:26-short-product}.
\end{corollary}

\begin{proof}
The denominator in~\eqref{eq:26-count-cut} is nondecreasing from block to block. By~\eqref{eq:26-cut-scales}, adding $cA$ entrances to the running count still gives the directional count~\eqref{eq:three-direction-count} for $c_0$ and then $c$ small enough. Step~{\bf 1} of~\autoref{prop:26-first-window} applies. We now take $v_1\leq\delta$.

\noindent{\bf 1.} \emph{The direction of motion at the cut.}
Use the same comparison ray throughout the history to the cut, as in~\autoref{lem:lamantin-cusp-mass} below. Let $h$ be its height at $l_1$ in the chart of the high visit and let $H_{\rm peak}$ be the maximum height there. Indeed the count at the cut tends to infinity by~\eqref{eq:26-cut-scales}, so the bounded count away from high visits and~\eqref{eq:lamantin-count-compare} put this block in such a chart. The estimates~\eqref{eq:lamantin-growth-upper} and~\eqref{eq:lamantin-speed-height} give
\bel{eq:26-ascent-height}
 A\lesssim n_B\lesssim h^2/H_{\rm peak},\qquad
 v_1\asymp h/H_{\rm peak},\qquad h v_1\gtrsim A .
\ee
The first bound excludes a vertical ray, and~\eqref{eq:three-log-speed} absorbs the error in the speed. In particular $h$ tends to infinity.

We claim that the height is increasing at the cut. Fix a large integer $J$. The preceding $J$ full blocks are available for large $L$, since $L\lesssim(\log l_1)^{\beta/2}$ and the initial time scale is of order $L^2$. By~\eqref{eq:lamantin-common-phase} their phase lengths are bounded above and below. They stay in the same chart since $|(\log h)'|\leq1$. On the descending branch the distance in phase from the peak would exceed the total length back to the earliest of these blocks for $\delta$ small depending on $J$, by~\eqref{eq:lamantin-peak}. In fact we can ensure $(\log h)'\leq-1/2$ throughout this range. The height in the earliest full block would be at least $c e^{c'J}h$ with absolute positive constants. Applying~\eqref{eq:lamantin-growth-lower} and~\eqref{eq:lamantin-count-compare} there gives
\begin{equation*}
 n_{B/2^J}\gtrsim e^{2c'J}h^2/H_{\rm peak}\gtrsim e^{2c'J}n_B .
\end{equation*}
This contradicts $n_{B/2^J}<c_0\sqrt{B_L^2+\mathcal V(B/2^J)}\leq n_B$ for $J$ sufficiently large. The peak itself is excluded by smallness of $v_1$.

\vskip.2cm
\noindent{\bf 2.} \emph{The time elapsed after the cut.}
Write $Z_1=(\va^1+\va^2)(l_1)$, $s_0=(\vb^1+\vb^2)(l_1)$ and $d_1=\rho(l_1)$. In the incoming chamber the sum of the first two coordinates of the unit comparison point is $1/(\sqrt2\,h)$ by~\eqref{eq:triangle-upper-half}. Reflections at the vertical sides preserve this sum. The distance estimate~\eqref{eq:lamantin-common-phase} gives $Z_1\asymp d_1/h$. To compute the velocity, keep the incoming chamber matrix fixed and use $d_1 p_*=Y_f(\Gamma+\dot\Gamma)$ from the proof of~\eqref{eq:lamantin-speed-height}. Differentiating the sum along the ray gives
\bse
\bel{eq:26-ascent-slope}
 d_1s_0=\frac{Y_f}{\sqrt2\,h}\Bigl(1-\frac{h'}h\Bigr)+O(d_1^{-2/3})
 \lesssim \frac{v_1^2}h .
\ee
Here the prime denotes the derivative in phase. The error follows by the same free velocity comparison as for each wall form. On the ascent $h'/h=\sqrt{1-(h/H_{\rm peak})^2}$, and $h$ and $v_1^{-1}$ grow at most as powers of $\log l_1$. Since $d_1\asymp\sqrt{D_1}$, we deduce
\bel{eq:26-ascent-time}
 \frac{U_1}{s_0}\gtrsim A v_1^{-2},\qquad
 \frac{Z_1}{D_1 U_1}\lesssim A^{-1}.
\ee
\ese
For $\eta\leq1$ and $\delta$ sufficiently small, the affine decrease of the speeds gives $U_i\geq U_1/2$ under~\eqref{eq:26-ascent-length}. As in Step~{\bf 3} of~\autoref{lem:three-scales}, the decrease of $\Xi_i$ gives $U_i(l_i-l_1)\leq i Z_1$ up to rapidly decreasing errors. This part of the argument starts at any entrance, since it follows by inserting $Z(l_i)=Z_1+s_0(l_i-l_1)$ and $U_1-U_i=(i-1)s_0$ in $\Xi_i\leq\Xi_1$. It follows that
\bel{eq:26-ascent-speed}
 D/D_1\lesssim 1+m/A,\qquad v_m\lesssim v_1^{1-\eta/2}.
\ee

\vskip.2cm
\noindent{\bf 3.} \emph{The sum of inverse sizes.}
By the angle identity~\eqref{eq:three-speed-angle} at each entrance and~\eqref{eq:26-ascent-speed}, we have $c_1\leq|x_i|\leq C_1$ for small $\delta$. Here we use $\sqrt{\zeta_i}\asymp B_L^{-1}$ and the preservation of the third row as in Step~{\bf 2} of~\autoref{prop:26-first-window}. These bounds use only the velocity estimates, independently of~\eqref{eq:26-window-stop}. For $m$ larger than a fixed constant the affine progression of $x_i$ up to rapidly decreasing errors has step of modulus at most $2C_1/(m-1)+o_L(1)<2c_1$. Thus its sign is constant. For smaller $m$ we have $\Theta_m\lesssim A^{-1}$ directly.

For lists longer than the fixed constant, since $k_{i+1}-k_i=x_i/2$, in the first case $|k_i|\geq A+c_1(i-1)/2$. In the second case the sizes decrease in steps at least $c_1/2$ down to the threshold in~\eqref{eq:26-ascent-end}. Comparing with the integral of $1/(1+x)$, we obtain in both cases
\begin{equation*}
 \Theta_m\leq C\bigl(1+\eta\log(1/v_1)\bigr).
\end{equation*}
The constant is independent of $\eta$ and $\delta$. By~\eqref{eq:26-ascent-speed} we have $v_m\exp(C_*\Theta_m)\lesssim v_1^{1-\eta/2-CC_*\eta}$. Choose $\eta$ so the exponent exceeds $1/2$ and then decrease $\delta$. This proves~\eqref{eq:26-window-stop} throughout the indicated range, which concludes the proof.
\end{proof}

\begin{proposition}[Continuation on the increasing branch of the prediction]
\label{prop:26-increasing}
In the setting of~\autoref{prop:26-first-window}, let $0<\nu<1$ be fixed. For $k_1 x_1>0$ and $0<v_1\leq\delta_\nu$ with $\delta_\nu$ sufficiently small, consider the reached part of the same alternation through
\bel{eq:26-increasing-length}
 m\leq A v_1^{-\nu}.
\ee
On this part one has, with a constant depending on $\nu$,
\bel{eq:26-increasing-goal}
 \max_{\substack{1\leq i\leq m\\ r_i\ {\rm reached}}} B_L|D_i^*|
     +\sqrt m\max_{2\leq i\leq m}|g_i|\lesssim_\nu 1.
\ee
In particular~\eqref{eq:26-short-product} holds with $\lambda=1/2$ on every portion through this range, including portions meeting the cut. The result uses the enlarged count~\eqref{eq:lamantin-relaxed} with any fixed $\gamma\geq0$ and fixed upper level.
\end{proposition}

For $\nu=2/3$ the length in~\eqref{eq:26-increasing-length} reaches the scale where the sum of the normalized speeds can first be comparable to $A$. The larger exponents allow continuation past this scale when the corresponding entrances are reached.

\begin{proof}
\noindent{\bf 1.} \emph{The number of entrances before the mass grows.}
The geometric estimates~\eqref{eq:26-ascent-time} and~\eqref{eq:26-ascent-speed} hold with $\nu$ in place of $\eta$, since their proofs only require $\eta\leq1$. We may take $m$ larger than the fixed constant in Step~{\bf 3} of~\autoref{cor:26-ascent}, the other cases following from~\autoref{prop:26-first-window} for small $v_1$. Thus $q_i=|k_i|\asymp A+i-1$ and $0<c_1\leq |x_i|\leq C_1$, with $x_i$ of the same sign as $k_i$.

We first check that, with $\ell=\log l_m$, one has
\bel{eq:26-increasing-count}
 m/A\lesssim_\nu (1+\log\ell)^{C_\nu}.
\ee
Indeed put $b=\min(m,\lfloor A v_1^{-2/3}\rfloor)$. The total contribution of the first $b$ entrances to the sum of the masses in~\eqref{eq:three-local-count} is at most
\begin{equation*}
 b v_b\lesssim b v_1\sqrt{1+b/A}\lesssim A .
\end{equation*}
Before the cut the square root of the sum of squared masses is $O(A)$, including the part of its block already reached, by~\eqref{eq:26-count-cut} and~\eqref{eq:26-cut-scales}. By the triangle inequality, all denominators through $l_b$ are $O(A)$ by~\eqref{eq:lamantin-count-compare}. Thus each block up to this entrance contributes at most $C A(1+\log\ell)^\gamma$ entrances. There are $O(1+\log\ell)$ blocks between $l_1$ and $l_b$ by the scale comparison in Step~{\bf 1} of~\autoref{prop:26-first-window}. This proves~\eqref{eq:26-increasing-count} for $b$. If $m>b$, we have $v_1^{-2/3}\leq (b+1)/A$ and $m/A\leq (v_1^{-2/3})^{3\nu/2}$, which gives the claim.

\vskip.2cm
\noindent{\bf 2.} \emph{The radius based at the first time.}
Keep the orders and norms of~\autoref{prop:26-first-window} but take $\partial=B_L E/\sqrt{D_1}$ and $V_i=\sqrt{D_1}u_i$ throughout. This leaves~\eqref{eq:26-window-step} unchanged. At the cut~\eqref{eq:26-window-in} holds with this normalization. At all entrances and through the orders used there one has, for small fixed $r_0$ and $0<r\leq r_0$,
\bel{eq:26-increasing-speed}
 [\partial V_i-x_i]_{r,i}\lesssim r,\qquad
 [V_i]_{r,i}\leq 2v_1+|x_i|r+Cr^2 .
\ee
Indeed the order two bound in Step~{\bf 2} of that proof now costs at most $C(1+m/A)v_1+O(D_1^{-1/4})$ by~\eqref{eq:26-ascent-speed} and $U_i\leq 2U_1$. This is bounded by~\eqref{eq:26-increasing-length}. For higher orders the ratio $D/D_1\lesssim\ell^C$ only changes the powers of $\ell$ in the estimates there. The same applies to the change of frame and the errors of~\eqref{eq:26-window-step}, for which we use the bound $O(D_1^{-1/8})$.

Choose $1<\alpha<1/\nu$ and set $s_i=s_1(A/q_i)^\alpha$ with $s_1$ a small fixed constant. Write $d_i=x_i/(2k_{i+1})=1-q_i/q_{i+1}$ for $i<m$. Then
\bel{eq:26-increasing-radii}
 s_i-s_{i+1}\geq\alpha d_i s_{i+1},\qquad
 \frac{v_1}{s_m}\lesssim_\nu s_1^{-1}v_1^{1-\alpha\nu}.
\ee
In particular $v_1/s_m$ can be made arbitrarily small after fixing $s_1$.

\vskip.2cm
\noindent{\bf 3.} \emph{Damping of the error in the product.}
Put $\Phi_i=\log(K_i/k_i)$ and
\begin{equation*}
 \Psi_i=R_i-R_1(x_*)-\sum_{h<i}\sigma_h\log(q_{h+1}/q_h).
\end{equation*}
The positivity of $K_i/k_i$ at the center will follow by induction. At the first time the quotient is one at the center. With $w=\alpha$, let $\mathcal Z_i=w[\Phi_i]_{s_i,i}+[\Psi_i]_{s_i,i}$, and write $\overline{\mathcal Z}_i$ for the same sum restricted to $s=s_{i+1}$ and order $p_{i+1}$. In the rest of this step brackets without indices denote this restricted norm. By~\eqref{eq:26-window-step} we have
\bse
\bel{eq:26-increasing-log}
 \begin{aligned}
 K_{i+1}/k_{i+1}&=(1-d_i)e^{\Phi_i}+d_i+J_i,\\
 J_i&=\frac{\partial V_i-x_i+e_i}{2k_{i+1}}
       -\frac{V_i}{4k_{i+1}}\partial(\Phi_i-\sigma_i\Psi_i),\\
 \Psi_{i+1}&=\Psi_i+\sigma_i(\Phi_{i+1}-\Phi_i)+e_i'.
 \end{aligned}
\ee
Assume $\mathcal Z_i\leq\epsilon$ for a small fixed $\epsilon>0$. By~\eqref{eq:26-increasing-speed},~\eqref{eq:26-increasing-radii} and the shift inequality in Step~{\bf 4} of~\autoref{prop:26-first-window} we obtain
\bel{eq:26-increasing-error}
 [J_i]\leq C d_i s+C D_1^{-1/8}
     +\frac{1+\epsilon}{2\alpha}(\mathcal Z_i-\overline{\mathcal Z}_i).
\ee
Indeed $[V_i]\leq (1+\epsilon)|x_i|s$ after choosing $s_1$ small and then $\delta_\nu$ small. The factor $1/2$ comes from $|x_i|/(4q_{i+1})=d_i/2$. This gives $[J_i]\leq 2\epsilon$ and positivity at the next center for large $L$. Taking the logarithm in the first line of~\eqref{eq:26-increasing-log} gives
\bel{eq:26-increasing-linear}
 \Phi_{i+1}=(1-d_i)\Phi_i+J_i+\mathcal E_i,\qquad
 [\mathcal E_i]\leq C\epsilon\bigl(d_i[\Phi_i]+[J_i]\bigr).
\ee
\ese
Indeed after extracting $e^{\Phi_i}$ the argument of the logarithm is $1+d_i(e^{-\Phi_i}-1)+e^{-\Phi_i}J_i$. The estimate follows from the power series in the truncated norm.

In the sum of the two norms the linear terms in $\Phi_i$ have coefficient $w-(w-1)d_i$. Choosing $\epsilon$ small absorbs $C(w+1)\epsilon d_i[\Phi_i]$ in this decrease. The term in $\mathcal Z_i-\overline{\mathcal Z}_i$ has coefficient at most $(w+1)(1+C\epsilon)(1+\epsilon)/(2\alpha)<1$, since $w=\alpha>1$. Consequently
\begin{equation*}
 \mathcal Z_{i+1}\leq \mathcal Z_i+C_\nu d_i s_{i+1}+C_\nu D_1^{-1/8}.
\end{equation*}
Since $\sum_{i<m}d_i s_{i+1}\leq s_1/\alpha$ and $\mathcal Z_1\lesssim_\nu s_1$ by restriction, the induction closes. This proves $|K_i(x_*)|\asymp q_i$ and bounds the positive orders of $P_i,R_i$ at $s_i$. The first transfer in~\eqref{eq:26-window-step} therefore gives $B_L|D_i^*|\lesssim1$ at every reached exit.

\vskip.2cm
\noindent{\bf 4.} \emph{The bound on shorter lists.}
We apply Steps~{\bf 5} and~{\bf 6} of~\autoref{prop:26-first-window}. For clarity, the changes of $K_i$ at half radius still cost $O(1)$ by~\eqref{eq:26-increasing-speed}, and the differences of successive velocities at quarter radius cost $O(s_i/m)$ by the affine progression and $v_1\leq s_m$. Thus the pairing in~\eqref{eq:26-window-alternating} applies with $q=A$ and $\Theta_m\lesssim1+\log(1+m/A)$. For the transport at $w_i=s_i/8$, the multiplier in~\eqref{eq:26-window-split} satisfies
\begin{equation*}
 [V_i/(4K_i)]_{w_{i+1},i+1}
 \leq (1+C\epsilon)\frac{|x_i|w_{i+1}}{4q_i}
 \leq w_i-w_{i+1}.
\end{equation*}
Indeed $K_i^{-1}=e^{-\Phi_i}/k_i$, $q_{i+1}/q_i=1+O(A^{-1})$ and $v_1/w_m$ is small. This verifies the absorption needed for~\eqref{eq:26-window-ratio}. Restoring the physical derivative now gives, for $2\leq i\leq m$,
\begin{equation*}
 |g_i|\lesssim_\nu
 \frac{v_1}{B_L s_m}\Bigl(\frac1a+
           \frac{(1+\log(1+m/A))^2}{A}\Bigr)+O(D_1^{-1/16})
 \lesssim_\nu m^{-1/2}.
\end{equation*}
The last step uses $a B_L=A$,~\eqref{eq:26-increasing-count} and $A\gtrsim\sqrt\ell$. Indeed, with $b=m/A$, the first term after multiplication by $\sqrt m$ is bounded by $C_\nu\sqrt{b/A}\bigl(1+(1+\log(1+b))^2/B_L\bigr)$, which tends to zero by the same count. For any portion $I$ in this prefix the interior terms cost $O_\nu(|I|/\sqrt m)=O_\nu(\sqrt{|I|})$. The localized identity~\eqref{eq:26-sum-interior} and the bound before the cut complete the proof.
\end{proof}

\paragraph{Ordered derivatives at the cut.}
We extend the calculation of~\autoref{prop:26-first-window} to the other spatial directions. This is needed for the signed shear at the exits from wall $1$. We will also use a different estimate for the two logarithms on the increasing part of the prediction. Both arguments start at the first cut~\eqref{eq:26-count-cut}.

Let $B_L$, $k_i$, $A$, $a$ and $D=2+l_m$ be as in~\eqref{eq:26-window-prediction}--\eqref{eq:26-window-cost}, and set $D_1=2+l_1$. Freeze the components of $E=\ve_3(l_1)$ at $x_*$ to obtain the fixed field $X$ of~\eqref{eq:lamantin-change-aligned}. On a time scale $D_0\in\{D_1,D\}$ use the four scaled fields
\bel{eq:26-ordered-fields}
 Y_0\coloneqq B_L X/\sqrt{D_0},\qquad
 Y_j\coloneqq\sqrt{L}\,\ehat_j/\sqrt{D_0}\quad(1\leq j\leq3).
\ee
We write $[f]_{s,p}=\sum_{n=0}^p s^n/n!\max_{|J|=n}|Y_J f(x_*)|$ for the ordered derivative norm and use $+$ to omit its constant term. Here $J$ is a word in the four fields and $Y_J$ is their ordered product. For velocity and logarithm estimates we use $p_i=4(m-i)+8$ as before. Any fixed additional power of $\log D$ can be added to all these orders, within the cutoff available at the first entrance. We use this freedom at a cut where further transfers will subsequently be considered. We retain the factorial weights throughout.

\begin{lemma}[Bounds in the fixed fields on the range of the first window]
\label{lem:26-ordered-window}
Under the hypotheses and on the range of~\autoref{prop:26-first-window}, with $\Theta_m$ as in~\eqref{eq:26-window-cost}, one has
\bel{eq:26-ordered-bound}
 [P_i]_{s_i,p_i,+}+[R_i]_{s_i,p_i,+}\lesssim1,\qquad
 s_i\gtrsim \exp(-C\Theta_m),
\ee
with the fields~\eqref{eq:26-ordered-fields} for $D_0=D$. In particular, with $\widetilde t_i=2+l_i$ and $\ell_i=\log l_i$, for some fixed $C$ one has
\bel{eq:26-window-all-first}
 |\ehat\log|C_i|(l_i,x_*)|\lesssim \sqrt{\widetilde t_i}\,\ell_i^C
\ee
through the last reached entrance.
\end{lemma}

\begin{proof}
We first justify the estimates for the input to the radius argument. The bound at $l_1$ for the positive orders of $P_1,R_1$ follows in all four fields from the incoming estimate in Step~{\bf 2} of the proof of~\autoref{prop:lamantin-count-only} below, since $\mathcal R_X=B_L$ at the cut, by~\eqref{eq:26-cut-scales} and the logarithmic ridge bound. The same calculation gives initial norms of size $\ell^C$ for the other components in~\eqref{eq:upper-transfer} and positive orders of the frame coefficients of size $O(D_1^{-1/8})$. This uses the directional count only through $l_1$. Indeed $L\lesssim(\log l_1)^{\beta/2}$ and $D/D_1\lesssim\ell^C$ give $p_1+O(1)\ll D_1^{\kappa/2}$ even with the stated reserve of orders. No estimate for the later entrances is needed for this input. In this lemma we need no gain of $1/a$ in the ordered norm of $R_1$.

Write $\partial=B_L E/\sqrt{D_0}$ and $V_i=\sqrt{D_0}u_i$. We have
\begin{equation*}
 \partial=Y_0+\sum_{j=1}^3 c_jY_j,\qquad
 [c_j]_{s,p_1+2}\lesssim D_1^{-1/8}\ell^C,\qquad c_j(x_*)=0
\end{equation*}
at a fixed sufficiently small radius, as in the proof of~\eqref{eq:26-window-in}. The differences of radii estimate for the ordered norm therefore applies directly to $\partial$ with a factor $1+O(D_1^{-1/8}\ell^C)$. The inequality follows from the same binomial inequality as in~\eqref{eq:lamantin-change-shift}, including products with the coefficients $c_j$.

The velocity estimates~\eqref{eq:26-window-speeds} now hold in the ordered norm. Indeed all the pairings of the fixed velocity derivatives are $O(B_L^{-2})$ by Step~{\bf 2} of~\autoref{prop:lamantin-direction} below. Projecting onto the incoming normal as in~\eqref{eq:three-speed-angle} gives
\begin{equation*}
 B_L|Xu_i|+\sum_j B_L|\ehat_j u_i|\lesssim1 .
\end{equation*}
The transverse second derivative estimate~\eqref{eq:three-transverse-second} and its application following~\eqref{eq:three-speed-angle} give, for any of the scaled derivatives $Y_b,Y_c$,
\begin{equation*}
 |Y_bY_c V_i|\lesssim
 \frac{\widetilde t_i |u_i|}{\sqrt{D_0}}+D_1^{-1/4}\ell^C .
\end{equation*}
All scaled derivatives of order $n\geq3$ cost at most $D_1^{1-n/2}\ell^{C(n+1)}$ through the stated orders, by the whole reflection product estimate in Step~{\bf 1} of~\autoref{prop:three-initial-jets}. In these bounds $D/D_1\lesssim\ell^C$ by Step~{\bf 1} of~\autoref{prop:26-first-window}, and all the field multipliers are polynomial in $\ell$. Thus for $D_0=D$ one has $[V_i]_{s,p_i}\leq v_m+Cs$ and $[\partial V_i]_{s,p_i,+}\lesssim s$, exactly as needed in~\eqref{eq:26-window-positive}.

The ordered product norm obeys the same multiplicative and reciprocal estimates as the one variable norm. The proof of the error estimate in~\eqref{eq:26-window-step} also applies in these fields. In fact all terms of the algebraic transfer of the other components of $F$ cost at most a fixed power of $\ell$ on the radii where the active logarithm has bounded positive orders. Each protected inverse costs $C\ell$ at its own entrance. One derivative costs at most a fixed power of $\ell$ times $\sqrt D$ upon restriction, since $s_m\gtrsim\ell^{-C}$ by~\eqref{eq:26-window-range} and the test~\eqref{eq:26-window-stop}. The transfer coefficient $f_i$ costs $D^{-1/2}\ell^C$. The product of the algebraic operator bounds is at most $\exp(CmD^{-1/2}\ell^C)$, and each differentiated term is additive and costs $O(\ell^C)$ after restriction. Summing the algebraic changes and the derivative terms through the reserve of four orders per transfer bounds the other components by a fixed power of $\ell$. In particular the errors in the product and ratio transfers remain $O(D^{-1/4})$ in the ordered norm used in Step~{\bf 4} of that proof. The reflection and free flight errors remain rapidly decreasing at these orders.

Repeat the induction in Step~{\bf 4} of~\autoref{prop:26-first-window}, increasing the fixed $M$ in the radius recurrence~\eqref{eq:26-window-radii} to absorb the ordered norm constants. The central estimate and the logarithmic expansion are unchanged. This proves~\eqref{eq:26-ordered-bound}, with $C_*$ in~\eqref{eq:26-window-stop} chosen sufficiently large in both calculations. Extracting a derivative in $Y_j$ from $G_i=(P_i-\sigma_i R_i)/2+\text{constant}$ costs at most $C/s_i$. Since $s_i^{-1}\lesssim\ell^C$ and $D/\widetilde t_i\lesssim\ell^C$, restoring $\ehat_j$ proves~\eqref{eq:26-window-all-first}.
\end{proof}

\begin{proposition}[Continuation on a longer increasing part]
\label{prop:26-long-increasing}
In the setting of~\autoref{prop:26-first-window}, fix $0<\nu<2$. If $k_1 x_1>0$ and $v_1=\sqrt{D_1}U_1\leq\delta_\nu$ with $\delta_\nu$ sufficiently small, then at every reached prefix of the same alternation of length
\bel{eq:26-long-increasing-length}
 m\leq A v_1^{-\nu}
\ee
one has both~\eqref{eq:26-increasing-goal} and~\eqref{eq:26-window-all-first}, with uniform constants depending on $\nu$. In particular the exponent $1/2$ in~\eqref{eq:26-short-product} is valid on every portion through this range, including portions meeting the cut.
\end{proposition}

\begin{proof}
\noindent{\bf 1.} \emph{The sizes and the time scale.}
The proof of~\eqref{eq:26-ascent-time} gives $U_1/s_0\gtrsim A v_1^{-2}$. Consequently $U_i\geq U_1/2$ and $\widetilde t_i/D_1\lesssim 1+i/A$ under~\eqref{eq:26-long-increasing-length}, also for $\nu\geq1$. We have $v_m\lesssim v_1^{1-\nu/2}$, so the velocity projection in Step~{\bf 3} of~\autoref{cor:26-ascent} still gives $c_1\leq |x_i|\leq C_1$. For $m$ larger than a fixed constant the affine progression has a constant sign. Smaller $m$ are already covered by~\autoref{lem:26-ordered-window} and~\autoref{prop:26-first-window}. Therefore $q_i=|k_i|\asymp A+i-1$ and $d_i=x_i/(2k_{i+1})=1-q_i/q_{i+1}>0$.

The proof of~\eqref{eq:26-increasing-count}, using the initial segment of length $\min(m,\lfloor A v_1^{-2/3}\rfloor)$, applies for every fixed $\nu<2$. In particular
\begin{equation*}
 m/A\lesssim_\nu(1+\log\ell)^{C_\nu},\qquad A\gtrsim\sqrt\ell .
\end{equation*}
Use $D_0=D_1$ in~\eqref{eq:26-ordered-fields} and $\partial=B_L E/\sqrt{D_1}$, $V_i=\sqrt{D_1}u_i$. Choose
\bel{eq:26-long-radius}
 \tfrac12<\alpha<\min(1,1/\nu),\qquad
 s_i=s_1(A/q_i)^\alpha .
\ee
We take $s_1$ small and fixed. Thus $s_{i+1}/s_i=(1-d_i)^\alpha$ and $v_1/s_m\lesssim s_1^{-1}v_1^{1-\alpha\nu}$. The second order estimate in the proof of~\autoref{lem:26-ordered-window} now gives, on this scale,
\bel{eq:26-long-velocity}
 \begin{aligned}
 |Y_jV_i|&\lesssim \sqrt L/B_L\quad(1\leq j\leq3),\qquad Y_0 V_i=x_i
       &&\text{at }x_*,\\
 [V_i]_{s,p_i,\geq2}&\lesssim v_1(1+i/A)s^2+D_1^{-1/8}s^2,\\
 [\partial V_i-x_i]_{s,p_i,+}&\lesssim v_1(1+i/A)s+D_1^{-1/8}s .
 \end{aligned}
\ee
Here $\geq2$ retains the orders at least two. The constants for higher orders follow as in that proof, absorbing fixed powers of $\ell$ in the error. In particular $v_1(1+i/A)s_i\lesssim s_1 v_1^{1-\nu(1-\alpha)}$, which can be made arbitrarily small. The bounds hold with the extra orders used in~\autoref{lem:26-ordered-window}.

\vskip.2cm
\noindent{\bf 2.} \emph{The linear part at a derivative order.}
Put $\Phi_i=\log(K_i/k_i)$ when $K_i/k_i>0$ at the center, and use $R_i$ with its constant term removed in the norms. The first and last lines of~\eqref{eq:26-increasing-log} still give
\begin{equation*}
 K_{i+1}/k_{i+1}=(1-d_i)e^{\Phi_i}+d_i+J_i,\qquad
 R_{i+1}-R_i=\sigma_i\bigl(\Phi_{i+1}-\Phi_i\bigr)
                  +\text{constant}+e'_i ,
\end{equation*}
where $J_i=(\partial V_i-x_i+e_i)/(2k_{i+1})-(V_i/(4k_{i+1}))\partial(\Phi_i-\sigma_i R_i)$.
At a word $J$ of length $n\geq1$, denote by $n_0$ the number of copies of $Y_0$ in it. The terms obtained by applying one of these copies to $V_i$ give the following linear map on the ordered coefficients of $\Phi_i,R_i$:
\bel{eq:26-long-matrix}
 M_{\sigma_i}\coloneqq
 \begin{pmatrix}
 1-d_i-b&\sigma_i b\\
 -\sigma_i(d_i+b)&1+b
 \end{pmatrix},\qquad b=n_0d_i/2 .
\ee
Indeed $Y_0V_i=x_i$ at the center. In the corresponding derivative of the product one may move the appended $Y_0$ back to the position where it differentiated $V_i$. The commutator terms are included in the errors below. The constant term in the update of $R_i$ has no contribution for $n\geq1$.

For $n_0>0$, set $w_{n_0}=\sqrt{(n_0+2)/n_0}$ and use the Euclidean norm of $(w_{n_0}Y_J\Phi_i,Y_JR_i)$. Conjugating~\eqref{eq:26-long-matrix} by $\operatorname{diag}(w_{n_0},1)$ makes the off-diagonal entries opposite and equal in modulus to $\sqrt{b(b+d_i)}$. The norm of this real matrix is exactly
\begin{equation*}
 b+d_i/2+\sqrt{(b+d_i/2)^2+1-d_i}.
\end{equation*}
Its logarithm is at most $b+C d_i b$, uniformly for $b\geq0$ and $0\leq d_i\leq1/4$. To see this, at $d_i=0$ the logarithm is $\operatorname{arsinh}b\leq b$. Its derivative with respect to $d_i$ at fixed $b$ vanishes for $b=0$, is $O(b)$ for $0\leq b\leq1$ by the mean value theorem, and is bounded for $b\geq1$. For $n_0=0$ take $w_0=2$. The conjugated matrix is then $\left(\begin{smallmatrix}1-d_i&0\\-\sigma_i d_i/2&1\end{smallmatrix}\right)$. Its norm is at most $\exp(d_i/4)$ for small $d_i$, by the symmetric part of the first order matrix and a uniform quadratic remainder. Thus both bounds are at most $\exp((1/2+Cd_i)n d_i)$.

Let $\mathcal Z_i(s,p)$ be the sum over $1\leq n\leq p$ of $s^n/n!$ times the maximum over words of length $n$ of these weighted Euclidean norms at $i$. This is equivalent, uniformly in $p$, to the sum of the two positive ordered norms. Write $\mathcal Z_i=\mathcal Z_i(s_i,p_i)$ and $\overline{\mathcal Z}_i=\mathcal Z_i(s_{i+1},p_{i+1})$. For sufficiently large $L$, the linear map~\eqref{eq:26-long-matrix}, followed by restriction to the next radius and order, has norm bounded by
\bel{eq:26-long-damping}
 \mathcal Z_i-\theta(\mathcal Z_i-\overline{\mathcal Z}_i)
\ee
for some $\theta>0$ depending only on $\alpha$. In fact $d_i=O(A^{-1})$, and multiplication by $(1-d_i)^{\alpha n}$ absorbs the preceding exponential, retaining a fixed fraction of this decrease. The lost orders only improve the bound.

\vskip.2cm
\noindent{\bf 3.} \emph{Control of the nonlinear and commutator terms.}
Assume $\mathcal Z_i+|\Phi_i(x_*)|\leq\epsilon$ with $\epsilon$ fixed and small. Set $s=s_{i+1}$. The differences of radii inequality gives
\begin{equation*}
 d_i s\,[\partial(\Phi_i,R_i)]_{s,p_{i+1}}
       \lesssim_\alpha \mathcal Z_i-\overline{\mathcal Z}_i,\qquad
 d_i\overline{\mathcal Z}_i\lesssim_\alpha
             \mathcal Z_i-\overline{\mathcal Z}_i .
\end{equation*}
The first inequality includes the differentiated constant term, and uses the small variable coefficients of $\partial-Y_0$.

For clarity, in differentiating $V_i\partial f$ the terms where no derivative hits $V_i$ cost $C v_1 [\partial f]_{s,p_{i+1}}$. The terms with two or more derivatives on $V_i$ cost $[V_i]_{s,p_{i+1},\geq2}[\partial f]_{s,p_{i+1}}$. Dividing by $4q_{i+1}$, by~\eqref{eq:26-long-radius}--\eqref{eq:26-long-velocity} these terms together are bounded by
\be
 \bigl(C_\nu(s_1^{-1}\delta_\nu^{1-\alpha\nu}
       +s_1\delta_\nu^{1-\nu(1-\alpha)})+o_L(1)\bigr)
       (\mathcal Z_i-\overline{\mathcal Z}_i).
\ee
Both exponents of $\delta_\nu$ are positive. We choose $\delta_\nu$ small at fixed $s_1$ before increasing $L$. The terms with exactly one field $Y_j$, $j\geq1$, hitting $V_i$ cost at most $C(\sqrt L/B_L)(\mathcal Z_i-\overline{\mathcal Z}_i)$. Indeed the number of possible positions is $n$, and the loss of radius controls the factor $nd_i$ after restriction. Only the terms accounted for in~\eqref{eq:26-long-matrix} remain.

The commutator of two fixed fields in~\eqref{eq:26-ordered-fields} is a combination of the scaled reference fields with coefficients bounded by $D_1^{-1/2}\ell^C$ in the same derivative norms, by the fixed reference Gevrey bounds. Commuting the appended field back through the ordered word uses at most $p_i^2$ insertions of one such commutator. For derivatives falling on its coefficients the ordered product rule in the factorial norm applies. Each insertion has one fewer field on the argument and costs at most a fixed power of $p_i$, $\ell$ and $s_m^{-1}$. This is $O(D_1^{-1/4})$ in the restricted norm, since these quantities grow at most polynomially in $\ell$. The small coefficients of $\partial-Y_0$ likewise cost $o(1)(\mathcal Z_i-\overline{\mathcal Z}_i)$. No reordering of the derivatives of the velocity itself is required. The errors of~\eqref{eq:26-window-step} cost $O(D_1^{-1/8})$ by the same ordered estimates as in~\autoref{lem:26-ordered-window}, since $s_m^{-1}\lesssim\ell^C$ by~\eqref{eq:three-log-speed} and~\eqref{eq:26-long-radius}. The other components stay bounded in the required restricted norms by a fixed power of $\ell$ throughout that chronological calculation.

We detail the use of the logarithm. At the center,
\begin{equation*}
 |J_i(x_*)|\lesssim d_i(v_1/s_i)\mathcal Z_i+D_1^{-1/8}.
\end{equation*}
The first line of the product update therefore gives positivity at the next center and
\begin{equation*}
 |\Phi_{i+1}(x_*)|\leq (1-d_i/2)|\Phi_i(x_*)|
             +C d_i(v_1/s_i)\mathcal Z_i+CD_1^{-1/8}.
\end{equation*}
For the positive ordered norms expand as in~\eqref{eq:26-increasing-linear}. The remainder in $\Phi_{i+1}=(1-d_i)\Phi_i+J_i+\mathcal E_i$ is bounded by
\begin{equation*}
 [\mathcal E_i]_{s,p_{i+1},+}
 \lesssim \epsilon\bigl(d_i[\Phi_i]_{s,p_{i+1},+}
                  +[J_i]_{s,p_{i+1},+}\bigr)
             +|J_i(x_*)|[\Phi_i]_{s,p_{i+1},+}.
\end{equation*}
This follows by extracting $e^{\Phi_i}$ before expanding the logarithm, using the product inequality on positive orders. All constant terms in these expansions have size at most $C\epsilon$. The positive norm of $J_i$ itself costs at most a constant times $\mathcal Z_i-\overline{\mathcal Z}_i$, plus $C d_i v_1(1+i/A)s+CD_1^{-1/8}$. This uses the shift inequality for the full first derivative and the last bound in~\eqref{eq:26-long-velocity}. Thus the nonlinear remainder, including its contribution with the opposite signs in the update of $R_i$, is absorbed in~\eqref{eq:26-long-damping} for small $\epsilon$.

Combining the estimates, choosing $L$ large and $\delta_\nu$ small, we obtain
\bel{eq:26-long-induction}
 \mathcal Z_{i+1}\leq\mathcal Z_i
    +C_\nu d_i v_1(1+i/A)s_i+C_\nu D_1^{-1/8}.
\ee
The sum of the first error is
\begin{equation*}
 \lesssim_\nu s_1 v_1 (1+m/A)^{1-\alpha}
 \lesssim_\nu s_1 v_1^{1-\nu(1-\alpha)} .
\end{equation*}
It follows that $\mathcal Z_i\leq\epsilon/2$ by the initial restriction and the choice of constants. The separate central estimate, starting with $\Phi_1(x_*)=0$, then gives $|\Phi_i(x_*)|\leq\epsilon/2$, upon decreasing $\delta_\nu$ and increasing $L$. This closes the induction. In particular $|K_i(x_*)|\asymp q_i$ and the positive ordered norms of both logarithms stay small. The transfer at any reached final exit gives $B_L|D_i^*|\lesssim1$ without using an inverse at the exit. Extracting the first derivatives in the scaled reference fields proves~\eqref{eq:26-window-all-first}.

\vskip.2cm
\noindent{\bf 4.} \emph{The ratio and the bound on shorter lists.}
We use the one variable calculation in Steps~{\bf 5} and~{\bf 6} of~\autoref{prop:26-first-window} for $E$. The positive orders along $E$ at $l_1$ retain the gain $1/a$ by~\eqref{eq:26-window-in}, with $D_1$ as scale. To pass from the fixed field norm just estimated to the powers of $E$, restrict to $s_i^\prime=s_i/4$. For order $k\geq1$ split the loss of $s_i$ into $k$ equal steps as in Step~{\bf 2} of that proposition. The resulting bound for $|\partial^k f(x_*)|$ is $\bigl((1+o_L(1))k/s_i\bigr)^k [f]_{s_i,p_i,+}$. Since $k!\geq(k/e)^k$, the weighted series at $s_i^\prime$ is dominated by a geometric series with ratio $e(1+o_L(1))/4<1$. All errors are polynomial times $D_1^{-1/8}$ and can be absorbed at the smaller radii. In these norms the changes of $K_i$ cost $O(1)$ at half radius and the logarithmic changes cost $O(q_i^{-1})$. The bounds~\eqref{eq:26-window-split} for the remainder follow.

The affine comparison of the velocity differences requires a slight refinement when $\nu\geq1$. At radius $s_{h+1}^\prime/4$ the center and first derivative differences of $V_{h+1}-V_h$ cost $C(v_1+s_{h+1})/m$ and $C/m$, respectively, by the bounds at the two ends of the affine progression. For the second derivative the difference costs $C v_1(1+m/A)/m$ by~\eqref{eq:26-long-velocity}. The higher order differences are rapidly small by the same velocity estimates. Therefore the full difference and its derivative cost, respectively,
\begin{equation*}
 C s_{h+1}\bigl(m^{-1}+s_{h+1}v_1/A\bigr),
 \qquad C\bigl(m^{-1}+s_{h+1}v_1/A\bigr),
\end{equation*}
up to an error $O(D_1^{-1/8})$. In comparing successive $Z_h^\circ$ of~\eqref{eq:26-window-split}, this adds $Cs_{h+1}v_1/(Aq_h)$ to the cost in Step~{\bf 5} of~\autoref{prop:26-first-window}. Its sum costs $C v_1/A$ because $\sum_h s_{h+1}/q_h\lesssim_\alpha s_1$. Thus pairing the alternating terms still gives~\eqref{eq:26-window-alternating} with $q=A$ and $\Theta_m\lesssim 1+\log(1+m/A)$.

For the transport of $Y_i=R_i-R_1(x_*)-F_i$ use $w_i=s_i^\prime/16$, after the fixed restriction just described. The multiplier $V_i/(4K_i)$ has norm at $w_{i+1}$ at most $(1+C\epsilon)|x_i|w_{i+1}/(4q_i)$. The ratio $v_1/w_m$ and the contribution of the higher velocity orders can be made arbitrarily small. Since $\alpha>1/2$, this multiplier is at most $w_i-w_{i+1}$ for sufficiently small $\epsilon$. Consequently the transport proof gives~\eqref{eq:26-window-ratio}. Restoring the physical derivative with $D_1$ as the time scale yields
\begin{equation*}
 |g_i|\lesssim_\nu
 \frac{v_1}{B_L s_m}\Bigl(\frac1a+
           \frac{(1+\log(1+m/A))^2}{A}\Bigr)+O(D_1^{-1/16})
 \lesssim_\nu m^{-1/2}.
\end{equation*}
The last step uses $A=aB_L$, $v_1/s_m\lesssim1$ and the bound on $m/A$ in Step~{\bf 1}. Inserting this estimate in~\eqref{eq:26-sum-interior} on each portion gives~\eqref{eq:26-short-product} with $\lambda=1/2$, as claimed.
\end{proof}

\begin{lemma}[A short continuation without division by the product]
\label{lem:26-shear-bridge}
In the setting of~\autoref{prop:26-first-window}, suppose the history reaches the first cut, the end of a prefix in~\autoref{lem:26-ordered-window}, or the end of a prefix in~\autoref{prop:26-long-increasing}. At the corresponding last entrance $l_b$, retain the estimates of these results through the extra orders specified after~\eqref{eq:26-ordered-fields}. Count $l_b$ as the first of the $M$ reached entrances, so the last index is $m=b+M-1$, now allowing any of the three walls. For some fixed $c>0$, whenever
\bel{eq:26-shear-bridge-length}
 M\leq c\log\log l_b,
\ee
one has, for every fixed $\tau>0$ and sufficiently large $L$,
\bel{eq:26-shear-bridge-bound}
 |\ehat\log|C_i|(l_i,x_*)|\lesssim_\tau \widetilde t_i^{1/2+\tau},
 \qquad |W(r_i)|+|S(r_i)|+|T(r_i)|\lesssim_\tau (2+r_i)^\tau .
\ee
The first estimate holds through the last entrance, and the second only at the exits already reached. We use the provisional amplitudes and the active margins of~\autoref{prop:three-first-only}. No sign or lower bound on $ST$ is needed for this continuation.
\end{lemma}

\begin{proof}
\noindent{\bf 1.} \emph{The input and the normalized derivatives.}
Put $D=2+l_m$, where $l_m$ is the last entrance of the short sequence, and write $\ell=\log l_m$. The time comparison in~\eqref{eq:three-mixed-times}, namely $D/\widetilde t_b\lesssim C^M\ell^{2\beta}$, gives $D/\widetilde t_i\lesssim\ell^C$ throughout this sequence. We take the ordered derivatives in the fixed fields $\ehat_j/\sqrt D$, using the same factorial norms as in~\autoref{lem:26-ordered-window}. Fix $p_i=8(m-i+1)+8$ through this sequence. The spare orders at $l_b$ cover all the orders needed here. By the estimates at the cut, or by the ordered norm estimates through the prefix preceding this continuation, there is a fixed $C_0$ such that at radius $\ell^{-C_0}$ the list $F=(\vS,\vT,P,P^{-1})$ has norm at most $\ell^{C_0}$ at $l_b$ through $p_b+2$ orders. Indeed the chronological estimate in these proofs controls the algebraic coefficients and the other components at the restricted radii, and the incoming estimate in Step~{\bf 2} of the proof of~\autoref{prop:lamantin-count-only} below at scale $D_1$ gives this input at the first cut. The smaller radius in the reference fields used here is covered by~\eqref{eq:26-ordered-fields}. The velocity norm costs $D^{-1/2}\ell^C$ at a fixed radius $\ell^{-C}$ through all the orders used below, by the whole reflection product and the logarithmic speed bounds as in~\eqref{eq:three-mixed-input}. This latter estimate does not require the coefficient bounds at entry in~\eqref{eq:three-mixed-input}.

\vskip.2cm
\noindent{\bf 2.} \emph{The successive restrictions.}
Choose a fixed large $K$, let $M_b^\circ=\ell^K$, and set $M_{i+1}^\circ=(M_i^\circ)^8$. The letter $M_i^\circ$ denotes only this positive radius parameter. We claim that $F(l_i)$ has norm at most $M_i^\circ$ at radius $(M_i^\circ)^{-1}$ through $p_i$ orders. Given this estimate, restrict the radius to
\begin{equation*}
 s_i=(C\ell(M_i^\circ)^2)^{-1}.
\end{equation*}
The positive orders of the active coefficient then cost at most $c_1/\ell$ by the loss of radius, with $c_1$ smaller than half the active margin constant in~\eqref{eq:rolling-coefficients}. Thus at this radius $C_i^{-1}$ costs at most $C\ell$ and $f_i$ costs at most $D^{-1/2}\ell^C$. Only the active coefficient is inverted. At half this radius a spatial derivative of $f_i$ in the reference frame costs at most $C\sqrt D\,s_i^{-1} D^{-1/2}\ell^C$. Changing to the moving frame costs at most the norm $M_i^\circ$ of its coefficients. Consequently the additive differentiated terms in the single-wall transfer~\eqref{eq:upper-transfer} cost at most $\ell^C(M_i^\circ)^3$ after restriction. The algebraic transfer acts on the list of size $M_i^\circ$ with bounded operator norm since its exponential has argument of size $D^{-1/2}\ell^C$ and the frame matrix transfers are algebraic. With a fixed further restriction for the transfer errors and their differentiated forms, the resulting norm of the list at the exit and next entrance is at most $(M_i^\circ)^8$ through $p_{i+1}$ orders, if $K$ is sufficiently large. This follows by the same chronological use of the transfer operators as in Step~{\bf 4} of~\autoref{prop:three-through-three}, using Step~{\bf 1} there for the errors at all retained orders. In particular the derivative term in a shear or torsion update is a first derivative of the wall integral multiplied by frame entries, and all other terms contain only the algebraic wall transfer. The cost of the new radius $(M_i^\circ)^{-8}$ is smaller than the radius used in that estimate. These arguments apply also at wall $3$.

For $c<1/(2\log 8)$ the definition of $M_i^\circ$ gives $\log M_i^\circ\lesssim\ell^{1/2}\log\ell=o(\ell)$. In particular the smallness of the wall integrals and the rapid error estimates just used are valid throughout the induction. Returning to unweighted derivatives through $p_i=O(1+\log\ell)$ costs at most $\exp(O(\ell\log\ell))$, which is absorbed at the switching level. The finite transfer estimates at this radius require neither a spatial neighborhood of a future center nor any inverse at a future exit. The radius calculation therefore establishes the claimed bounds inductively, including at the last entrance.

Extracting the derivative of the active logarithm at $s_i$ costs at most $C\sqrt D/s_i$ by expansion at its nonzero value there, since the positive orders are smaller than half its margin. The stated time comparison and $M_i^\circ=D^{o(1)}$ prove the first bound of~\eqref{eq:26-shear-bridge-bound}. If the last exit is reached we apply the same transfer once at order zero. Thus also the amplitudes at every reached exit are $D^{o(1)}$, which proves the second bound.
\end{proof}

The radius in this calculation deteriorates with the total number of transfers since $l_b$. The conclusion cannot serve again as the polynomial input in Step~{\bf 1} at an arbitrary subsequent cut.

\subsection{Localization in the monotone velocity variable}
We now work with the signed shear test~\eqref{eq:signed-shear-exits}. Let $y(v)=\log(1/\mathfrak b(v))$, where $\mathfrak b=-G(\barrew,\vb)$, and $\ell(v)=\log v$ as in~\autoref{prop:relative-wall-shear}. For a completed exit $r_j$ from wall $1$, put $f_j=-u_j/C_j$ and use the projected field $X_j$ of~\eqref{eq:projected-wall-field}. We may instead take $X_j=\ve_2(l_j)$. In either case freeze its components at the entrance. Write $\mathbf a_j$ for the three components of $X_j$ in the reference frame and put
\begin{equation*}
 \omega_j=(\ehat_1,\ehat_2,\ehat_3)\log|T|(l_j,x_*),
 \qquad \omega_0=(\ehat_1,\ehat_2,\ehat_3)\log|T|(t_0,x_*).
\end{equation*}
Thus $X_j\log|C_j|(l_j,x_*)=\mathbf a_j\cdot\omega_j$ at wall $1$. Number only wall $1$ in the predecessor notation $j^-$, with $j^-=0$ before its first entrance. The two logarithms in $\omega_j-\omega_{j^-}$ are taken at active entrances or the initial slice.

For each integer $p\geq0$ let $\mathcal I_p(t)$ consist of the completed wall $1$ reflections through $t$ with $p\leq y(l_h)<p+1$. Introduce the signed primitive of the differences and a signed sum weighted by the later impulses,
\bse
\bel{eq:26-shear-bin-primitive}
 \mathcal U_p(j)\coloneqq
  \sum_{\substack{h\in\mathcal I_p(t)\\h\leq j}}
              (\omega_h-\omega_{h^-}),
\ee
\bel{eq:26-shear-bin-signed}
 \mathcal B_p(t)\coloneqq
  \max_{\substack{r\leq t\\r\ {\rm exit\ at\ wall}\ 1}}
   \biggl|\sum_{\substack{j:\,A_j=1\\r_j\leq r}}
            f_j\,\mathbf a_j\cdot\mathcal U_p(j)\biggr| .
\ee
\ese
The maximum of an empty set is zero. Since $y$ is nondecreasing, the first sum either vanishes or is the difference of the last retained $\omega_h$ and the predecessor of the first retained $\omega_h$ in its interval. In particular it uses no derivative of an inactive coefficient and remains well defined across a zero of the product between the two times.

\begin{proposition}[A local signed criterion for the relative shear]
\label{prop:26-shear-local-signed}
In dimension three use the hypotheses of~\autoref{cor:signed-shear-exits}, with the provisional margins up to the observation $t$. Then for some $c>0$ and a fixed $C$,
\bel{eq:26-shear-bin-bound}
 \begin{aligned}
 \sum_{k\geq0}\max_{r\in\mathcal R_k}
  \frac{\mathfrak b(r)|W(r)|}{|S(r)|+\ell(r)^{-1}}
 &\lesssim L^{-c}(1+\log L)^C\\
 &\quad+\sum_{p\geq0}(1+p)e^{-p}\mathcal B_p(t).
 \end{aligned}
\ee
In the last term the signs of both the earlier differences and the later impulses are retained. In particular a sufficient estimate for~\eqref{eq:signed-shear-exits} is
\bel{eq:26-shear-local-test}
 \sum_{p\geq0}(1+p)^2e^{-2p}
   \max_{\substack{j:\,A_j=1\\r_j\leq t}}
      |\mathbf a_j\cdot\mathcal U_p(j)|=o_L(1)
\ee
uniformly through the observations. For this test the projected direction at a later entrance acts on a difference of two logarithmic derivatives at earlier active entrances. Neither an integral of the absolute changes at wall $2$ nor a lower bound for the product between these entrances is required.
\end{proposition}

\begin{proof}
\noindent{\bf 1.} \emph{Reversal of the signed sums.}
By telescoping $\omega_j=\omega_0+\sum_p\mathcal U_p(j)$. At a reached completed exit $r$ from wall $1$ we therefore have the exact finite identity
\bel{eq:26-shear-reverse}
 \begin{aligned}
 \sum_{\substack{j:\,A_j=1\\r_j\leq r}}
       f_j\mathbf a_j\cdot\omega_j
 &=\omega_0\cdot
       \sum_{\substack{j:\,A_j=1\\r_j\leq r}} f_j\mathbf a_j\\
 &\quad+\sum_{p\geq0}
       \sum_{\substack{h\in\mathcal I_p(t)\\r_h\leq r}}
       (\omega_h-\omega_{h^-})\cdot
          \sum_{\substack{j\geq h,\ A_j=1\\r_j\leq r}} f_j\mathbf a_j .
 \end{aligned}
\ee
We can equivalently keep the second term with the primitive $\mathcal U_p(j)$ at each $j$. Reversing the finite sums retains the signed suffix of impulses. The initial derivative is bounded by the initial margins and data. Its multiplier is $O(\ell(t_0)\mathfrak b(t_0))$ by the boundedness of the fields and~\eqref{eq:three-causal-tail}.

\vskip.2cm
\noindent{\bf 2.} \emph{The observation weights.}
The signed shear formula~\eqref{eq:signed-shear-derivatives} and its proof give
\begin{equation*}
 W(r)+\lambda_r S(r)=
 -\sum_{\substack{j:\,A_j=1\\r_j\leq r}} f_j\mathbf a_j\cdot\omega_j
         +O((2+r)^{1/3}\ell(r)^C).
\end{equation*}
Here $\lambda_r=0$ if $X_j=\ve_2(l_j)$, while in the projected formula $\lambda_r$ is bounded by~\autoref{lem:projected-wall-velocity}. At $r\in\mathcal R_k$ one has $\ell(r)\asymp1+k$ and $\mathfrak b(r)\leq e^{-k}$. The error and $\lambda_r S(r)$ cost at most $C(1+k)^C e^{-k/3}$ in the quotient, by the radial and ridge estimates used in the proof of~\autoref{cor:signed-shear-exits}. All occupied $k$ start at $\log L-O(1)$. Their sum, together with the initial contribution of Step~{\bf 1}, is bounded by the first term of~\eqref{eq:26-shear-bin-bound}.

In~\eqref{eq:26-shear-reverse}, only $p\leq k$ can contribute at an exit $r\in\mathcal R_k$, since $y(l_h)\leq y(r_h)\leq y(r)$. Dividing by $|S(r)|+\ell(r)^{-1}$ costs at most $C(1+k)$. With absolute values taken after the sum defining each $\mathcal B_p$, the remaining contribution is bounded by
\begin{equation*}
 \sum_{k\geq0}(1+k)e^{-k}\sum_{p\leq k}\mathcal B_p(t)
 \lesssim \sum_{p\geq0}(1+p)e^{-p}\mathcal B_p(t).
\end{equation*}
This proves~\eqref{eq:26-shear-bin-bound}.

\vskip.2cm
\noindent{\bf 3.} \emph{The test using only two active traces.}
Only indices $j$ with $y(l_j)\geq p$ can contribute to~\eqref{eq:26-shear-bin-signed}. At the first such entrance the causal tail~\eqref{eq:three-causal-tail} bounds the sum of all later $|f_j|$, including the first one, by $C(1+p)e^{-p}$. Consequently
\begin{equation*}
 \mathcal B_p(t)\lesssim (1+p)e^{-p}
 \max_{\substack{j:\,A_j=1\\r_j\leq t}}
      |\mathbf a_j\cdot\mathcal U_p(j)|.
\end{equation*}
This proves the sufficient estimate~\eqref{eq:26-shear-local-test}. All terms are evaluated at already reached times.
\end{proof}

\begin{corollary}[Protection and detection through the first extended range]
\label{cor:26-shear-verified-range}
In the setting of~\autoref{prop:26-shear-local-signed}, use the prepared data and the enlarged count as in~\autoref{prop:26-first-window}. Up to the first cut, on the reached prefix of~\autoref{lem:26-ordered-window} or~\autoref{prop:26-long-increasing}, and through the subsequent short continuation of~\autoref{lem:26-shear-bridge}, one has~\eqref{eq:signed-shear-exits} uniformly, without adding a condition of selection. On these ranges the protection and detection conclusions of~\autoref{cor:signed-shear-exits} follow. The assertion about the signed shear also holds when some of the subsequent short transfers are at wall $3$.
\end{corollary}

\begin{proof}
Use first the original entry estimate~\eqref{eq:three-block-jets} through the cut. For every wall $1$ entrance before the end of the extended prefix, the ordered derivative bounds give $|\omega_j|\lesssim\sqrt{\widetilde t_j}\,\ell_j^C$. On the subsequent short sequence~\eqref{eq:26-shear-bridge-bound} we have $|\omega_j|\lesssim \widetilde t_j^{1/2+\tau}$ for any fixed sufficiently small $\tau>0$. Hence on the whole indicated history and the initial slice we have $|\omega_j|\lesssim \widetilde t_j^{1/2+2\tau}$. This includes the predecessor of the first wall $1$ entrance in each interval of~\eqref{eq:26-shear-bin-primitive}.

For each $p$ and each $j$ the nonzero primitive $\mathcal U_p(j)$ telescopes to two such entrance values. The corresponding times satisfy $y(l_h)\leq p+1$, for both the last index $h$ in that sum and the predecessor of its first index. By the radial and logarithmic ridge bounds one has $2+l_h\lesssim e^{2(p+1)}(1+p)^{2\beta}$ at these times. Since the coefficients of $X_j$ are uniformly bounded, it follows that
\begin{equation*}
 |\mathbf a_j\cdot\mathcal U_p(j)|
 \lesssim_\tau (1+p)^C e^{(1+4\tau)p}.
\end{equation*}
Inserting this bound in~\eqref{eq:26-shear-local-test}, choosing $4\tau<1$, gives a convergent exponential sum starting at $\log L-O(1)$. Hence the bound in~\eqref{eq:26-shear-bin-bound} is $o_L(1)$, as desired. No exit beyond the range of the derivative estimates enters the proof.
\end{proof}

\begin{proposition}[Extension of the shear estimate past a controlled prefix]
\label{prop:26-shear-string-bridge}
Use the hypotheses and one of the starting entrances of~\autoref{lem:26-shear-bridge}, with its reserve of orders chosen sufficiently large. On the subsequent reached sequence of entrances ending at $l_j$, write $D=2+l_j$, $\ell=\log l_j$. Group the visits as in~\autoref{prop:three-linear-strings}: alternating strings of single visits to walls $1,2$ and groups $2,3,2$ counted with length one, attaching the separating visits to wall $3$ to the preceding string. A possible initial visit to wall $3$ is treated separately. Write $m_1,\ldots,m_b$ for the lengths so counted. For each fixed sufficiently small $\tau>0$, if
\bel{eq:26-shear-long-bridge}
 \Bigl(\prod_{\nu=1}^b2m_\nu\Bigr)\log\ell
           \leq c_\tau\log D ,
\ee
then the derivative and amplitude estimates~\eqref{eq:26-shear-bridge-bound} and the conclusion~\eqref{eq:signed-shear-exits} of~\autoref{cor:26-shear-verified-range} hold on the entire indicated history.

For a single subsequent alternation, one can therefore take length $c_\tau\log D/\log\ell$, irrespective of the sign of the intervening product, and include a following visit to wall $3$.
The same conclusions hold with~\eqref{eq:26-shear-long-bridge} replaced by the following effective budget: start with a sufficiently large fixed $A_1$, recursively use the radius exponent $B$ of~\eqref{eq:26-shear-mass-radius} below in each string and set $A_{\nu+1}=B+C_5$. Here the constants are those of the proof and $G$ is computed on the observed string. It suffices that $A_{b+1}\log\ell\leq c_\tau\log D$. The criterion concerns the portions on which the estimates have been proved and is not an extra stopping condition in the selection of solutions.
\end{proposition}

\begin{proof}
\noindent{\bf 1.} \emph{The incoming lists.}
At the starting entrance the four-field estimates in~\autoref{lem:26-ordered-window} or~\autoref{prop:26-long-increasing}, or the estimates at the cut, give the full bound on $F=(\vS,\vT,P,P^{-1})$ in~\eqref{eq:three-string-input} for a fixed sufficiently large $A$. Here the reference fields alone suffice, and any fixed power of $\ell$ required in the number of orders is available by the stated order reserve of~\eqref{eq:26-ordered-fields}. This is the only use of the past in Steps~{\bf 1}--{\bf 5} of the proof of~\autoref{prop:three-linear-strings}. In particular the velocity estimate in its input comes from the full product of reflections, independently of the earlier logarithms, and the fixed-cut comparison uses only the polynomial provisional amplitudes. An initial visit to wall $3$ costs just a fixed increase of the input exponent, by the active inversion and one derivative of its integral as in~\autoref{lem:26-shear-bridge}. The time comparison~\eqref{aux33:eq:three-string-time} applies without change, with $D/(2+l_h)=D^{o(1)}$ on the whole indicated sequence. For the effective budget, both choices in the minimum~\eqref{eq:26-shear-mass-radius} are at least $2A_\nu$, so $b=O(\log\ell)$ also in this case. Each string has times within fixed powers of $\ell$ and there are at most a fixed power of $\ell$ physical visits altogether by the logarithmic count. Thus~\eqref{aux33:eq:three-string-time} gives the same comparison even when an individual string is longer than the length allowed by~\eqref{eq:26-shear-long-bridge}. The polynomial number of cutoff orders and the comparison $D/(2+l_h)=D^{o(1)}$ are sufficient for absorption of the exponential fixed-cut errors in each string.

\vskip.2cm
\noindent{\bf 2.} \emph{The string estimate in terms of its mass.}
At the start of string $\nu$, let $A_\nu$ be the exponent in~\eqref{eq:three-string-input}, and let $\rho_0=v\ell^{-2A_\nu-C_0}$ as in Step~{\bf 3} of~\autoref{prop:three-linear-strings}. Write $\lambda_\nu=\ell^{A_\nu+C}$ with $C$ sufficiently large. The proof of~\eqref{eq:three-string-series} gives
\begin{equation*}
 |\mathcal N a_k|_{\rho,q'}\lesssim
      (\rho/\rho_0)\ell^C\lambda_\nu^{2k},\qquad
      0\leq\rho\leq\rho_0/2 ,
\end{equation*}
where $\mathcal N$ multiplies the derivative of order $k'$ by $k'$, $q'$ is the available order after the losses for that string, and the coefficients and norm have the meaning of Step~{\bf 4} of that proof. Suppose the positive norms of all $\log|b_h|$ are at most one. Set $G=\sum_{h=2}^{m_\nu}|b_h(x_*)|$. Since $\sum_{h=2}^{m_\nu}|b_h|_{\rho,q'}\leq eG$, the factorial estimate in~\eqref{eq:three-string-dilation} gives
\begin{equation*}
 \max_{h\leq m_\nu}|\log|b_h||_{\rho,q',+}
 \lesssim (\rho/\rho_0)\ell^C\lambda_\nu\sinh(2e\lambda_\nu G)
\end{equation*}
for $h\geq2$; the initial factor is estimated directly. This proves the same improvement as in Step~{\bf 4} at the radius
\bel{eq:26-shear-mass-radius}
 \rho_1=v\ell^{-B},\qquad
 B=\min\Bigl(2m_\nu(A_\nu+C_4),\,
      3A_\nu+C_6+\frac{2e\lambda_\nu G}{\log\ell}\Bigr),
\ee
with the fixed $C_6$ sufficiently large. Indeed either the length estimate in~\eqref{eq:three-string-radius} or the preceding bound makes the positive norms at most $\ell^{-4}$ by continuity from radius zero. The exponents in the series are uniform in $A_\nu$ as in the original proof. The factors of $v$ in that derivation are small as long as $\ell^{A_\nu}\leq D^{\tau/4}$, which will hold below. The estimate~\eqref{eq:26-shear-mass-radius} is an alternative to the length loss; it can also be used solely for an observed prefix.

\vskip.2cm
\noindent{\bf 3.} \emph{The outgoing lists.}
Step~{\bf 5} of~\autoref{prop:three-linear-strings} applies at the radius just obtained: the active inverses and the integrals of the completed visits cost at most powers of $\ell$ and $v\ell^C$, respectively. Each differentiated integral costs $\ell^{B+C}$, giving~\eqref{eq:three-string-output}. In particular the full norm of $F$ at the outgoing trace is at most $\ell^{B+C}$. At a separating visit to wall $3$ the active coefficient has received no differentiated integral; its positive orders are small by the same estimate, so only this coefficient is inverted. The group $2,3,2$ uses the corresponding calculation with length one. Thus $A_{\nu+1}=B+C_5$ suffices for the next input. Using the first member of the minimum in~\eqref{eq:26-shear-mass-radius} gives precisely the product bound~\eqref{eq:three-string-budget}, now with the fixed exponent at the starting entrance of the present calculation. Under~\eqref{eq:26-shear-long-bridge}, or directly from the effective budget, we can choose $c_\tau$ so that all losses satisfy $\ell^{B+C}\leq D^{\tau/4}$. The cutoff orders are spent as in that proof and remain available at each reached entrance. There is no use of a large radius restored spontaneously at a return.

Extracting the first derivatives and using the comparison of times proves~\eqref{eq:26-shear-bridge-bound}, on decreasing the parameter in the radius losses if necessary for the stated $\tau$. We apply the estimate of~\autoref{cor:26-shear-verified-range} to the enlarged range of entrances: in its proof the endpoint derivatives at all attained active entrances satisfy the same power bound with exponent $1/2+2\tau$ as before. Thus the series in~\eqref{eq:26-shear-local-test} is uniformly summable with an inverse power of $L$, and~\eqref{eq:signed-shear-exits} follows. This proves the desired extension without using any exit beyond the observation.
\end{proof}

\section{Small products and individual wall coefficients under the projected law}\label{sec:three-product}
\subsection{Variations of the initial data and their probability laws}
\label{subsec:elephant-initial}

\paragraph{Two independent parameters.}
We use the frame introduced in Proposition~\ref{prop:three-start}. The variation of the initial Kasner direction in Section~\ref{subsec:angular-rank} concerns the value of the velocity, whereas the derivative relevant to the two coupled wall coefficients is $X=\ve_3\vb$. In particular, with the timelike vector $V=w^1+w^2=(1/2,3/2,3/2)$ introduced in Section~\ref{sec:three-individual}, we set
\be
 d_0=G(-V,\vb(t_0)),\qquad h_0=G(-V,X(t_0)).
\ee
The quotient $h_0/d_0$ measures the longitudinal component of the initial derivative. Both the direction of the velocity and this quotient will be used as coordinates in the distribution of the initial data. The quotient is well-defined on our initial family since $d_0\asymp L^{-1}$.

We first record the local freedom allowed by the constraints. The following construction prescribes the derivatives at one point without changing the values of the initial fields there. It does not by itself give uniform probability estimates on a common region.

\begin{lemma}[A longitudinal variation of the first derivatives]\label{lem:local-three-jet}
In dimension $3$, at a point of Gevrey vacuum data with $d_0>0$, one can preserve the values of $\va,\vb,\vS,\vT$ and prescribe the changes of the first derivatives
\be
 \Delta(\ve_3\vb)=\theta\vb_0/d_0,\qquad
 \Delta(\ve_3\va)=\theta(\vb^3-\vbtot)_0V/d_0^2,
\ee
keeping the remaining first derivatives fixed. One can adjust the second derivatives of $\va$ so that the constraints hold at the point. In the fixed frame $\ve_1=\del_1$, $\ve_2=\del_2$, $\ve_3=\del_3+x^2\del_1$, if the original scalar components are Gevrey-$s$ functions of $x^3$ alone, these variations are realized by a local family of exact Gevrey-$s$ vacuum data, for sufficiently small $\theta$ and $s>1$.
\end{lemma}

\begin{proof}
The changes of $2G(\vb,\ve_3\va)$ and $2\ve_3(\vb^3-\vbtot)$ in the third momentum constraint~\eqref{Jscr-explicit} below cancel since $G(\vb_0,V)=-d_0$. The other momentum constraints are unchanged. The coefficient of $\ve_3^2\va^1$ in the Hamiltonian constraint~\eqref{Hscr-explicit} equals $-2\wtot{3}{}$ and is nonzero. We choose this second derivative to cancel the change of the residual, and the commutator constraint determines the antisymmetric part of the second derivatives with the frame fixed.

For data depending only on $u=x^3$, the only nonzero commutator up to antisymmetry is $[\ve_2,\ve_3]=\ve_1$. The first two frame vectors annihilate the scalar components and $\ve_3$ acts as $\del_u$. We prescribe the five functions $\va^2,\va^3,\vb^2,\vb^3,\vS_1{}^2$ with the desired changes of their slopes. The momentum equations determine $\del_u\vS_1{}^3,\del_u\vS_2{}^3,\del_u\vb^1$ with respective coefficients $1,1,-2$. The scalar constraint determines $\del_u^2\va^1$ with the coefficient above. Introducing $\del_u\va^1$ as an unknown gives a first-order system of ordinary differential equations with Gevrey forcing and analytic dependence on the unknowns. Local existence, followed by differentiation of the system with Gevrey factorial weights, yields a Gevrey family on a common smaller interval. The prescribed slopes and the momentum equations give the desired longitudinal variation at the specified point.
\end{proof}

We now use a more explicit family, defined on a fixed region for both parameters. In contrast with Proposition~\ref{prop:three-start}, the total velocity need not be spatially constant. We use the local projection on a region with boundary and do not require that the initial mean curvature be constant.

\begin{proposition}[A two-parameter family of vacuum initial data]\label{prop:elephant-two-parameters}
Fix a regular analytic arc $p$ of the Kasner circle on which $|p_1-p_2|$ and $1-p_3$ are bounded below by positive constants. On a sufficiently small fixed coordinate ball, for each sufficiently large $L$, one can construct a family of analytic vacuum initial data parametrized by $(\theta,\eta)$ in a fixed rectangle, with the comparison bounds~\eqref{eq:balanced-scales}, the initial heights and coefficient margins of Proposition~\ref{prop:three-start}, the bound~\eqref{eq:unscaled-start}, and the transverse bound~\eqref{eq:three-transverse-start}. These bounds and a positive initial Gevrey radius are uniform over the rectangle and the region. The data depend analytically on the two parameters.

At each spatial center $y$ let $P_y=\va(t_0,y)/\rho_0(y)$, which is independent of the two parameters, and let $\omega_0$ be the unit direction of the projection of $\vb_0$ onto $P_y^\perp$. In a local angular coordinate on this circle, the map
\bel{eq:elephant-joint-initial}
 (\theta,\eta)\longmapsto (\omega_0,h_0/d_0)
\ee
has a uniformly bounded differential and inverse differential on the rectangle for all sufficiently large $L$. After possibly decreasing the fixed rectangle, it is injective with a uniform lower Lipschitz bound, independently of $y$ and $L$.
\end{proposition}

\begin{proof}
\noindent{\bf 1.} \emph{The choice of the free functions.} We use the frame of Proposition~\ref{prop:three-start}, put $u=x^3$, and choose $\kappa$ with $\kappa(p_1-p_2)>0$. Set $p_\theta(u)=p(u+\theta)$ and let
\bel{eq:elephant-seed}
 \va=L(1+\kappa u,2-\kappa u,3),\qquad
 m(u)=\lambda(\theta)e^{\eta u}/L,
 \qquad \vb^3=mp_{\theta,3},\quad \vb^1+\vb^2=m(1-p_{\theta,3}).
\ee
Here $\lambda(\theta)=(2\sum_i i(1-p_i(\theta)))^{-1}$, as in the normalization of the initial radial velocity. Write $b=\vb^1-\vb^2$ and $b_0=m(p_{\theta,1}-p_{\theta,2})$. Fix $s_2>0$. The momentum constraints are satisfied by the choice
\bel{eq:elephant-momentum}
 \vS_1{}^2=2\kappa Lb+2\del_u\big(m(p_{\theta,3}-1)\big),
 \qquad \vS_1{}^3=0,\qquad \vS_2{}^3=s_2 .
\ee
Indeed, the first two momentum constraints vanish as in Proposition~\ref{prop:three-start}. The third one is $2\kappa Lb-\vS_1{}^2+2\del_u(\vb^3-\vbtot)=0$; here $\vbtot=m$, so the derivative of the total velocity must be included. This is the only change in this part of the constraint calculation.

\vskip.2cm
\noindent{\bf 2.} \emph{Solution of the scalar constraint.} The volume density is $e^{-6L}$, and the derivatives of the metric exponents are unchanged. The Kasner relations give $G(\vb,\vb)=(b^2-b_0^2)/2$. Substituting~\eqref{eq:elephant-momentum} into the scalar constraint gives
\bel{eq:elephant-hamiltonian}
 b^2+ e^{-2L(1-2\kappa u)}(\vS_1{}^2)^2
 = b_0^2-e^{-4L(1+\kappa u)}
 -s_2^2e^{-2L(1+\kappa u)}-4\kappa^2 L^2e^{-6L}.
\ee
The total velocity need not be differentiated in this equation. On a fixed small complex neighborhood of the spatial interval and the parameter rectangle, $|\kappa u|<1/4$, $|b_0|\gtrsim L^{-1}$, and $|m|+|\del_u m|\lesssim L^{-1}$. On the circle $|b-b_0|=MLe^{-L}$ the difference $|b^2-b_0^2|$ is at least $cMe^{-L}$, whereas all other terms in~\eqref{eq:elephant-hamiltonian} are bounded by $C e^{-L}$ for fixed $M$ and large $L$. We first choose $M$ large, then $L$ large. Rouch\'e's theorem gives the unique simple root in this disk, the local analytic roots agreeing on overlaps. The root is real for real arguments and satisfies $b^2<b_0^2$, hence the velocity is future timelike. By Cauchy's estimates, on a smaller fixed neighborhood we have
\bel{eq:elephant-small-root}
 \vb=mp_\theta+\Obig(Le^{-L}),
\ee
also after any fixed number of spatial and parameter derivatives (with constants depending on the orders). The analytic power series bounds imply a common Gevrey radius. All wall heights are positive multiples of $L$, and $\vS_1{}^2=2\kappa Lm(p_{\theta,1}-p_{\theta,2})+\Obig(L^{-1}+L^2e^{-L})$ is uniformly positive. The other dominant wall coefficients are $1/2$ and $s_2/2$. By decreasing the fixed rectangle and the spatial region, the initial comparisons and the compression margins follow as in Proposition~\ref{prop:three-start}, since $m\asymp L^{-1}$ and $Y=1/2$ at $u=0$ to leading order. One takes $t_0=c_3^2L^2$ for the whole family.

\vskip.2cm
\noindent{\bf 3.} \emph{Transverse norm and longitudinal coordinate.} By~\eqref{eq:elephant-small-root} and $\del_u m=\eta m$ we obtain
\be
 X=m(\del_u p_\theta+\eta p_\theta)+\Obig(Le^{-L}),\qquad
 G(X,X)=m^2|\del_u p_\theta|^2+\Obig(e^{-L}).
\ee
We use $G(p_\theta,p_\theta)=G(p_\theta,\del_u p_\theta)=0$ and $\sum_i\del_u p_{\theta,i}=0$. This gives the transverse lower bound of order $L^{-2}$ even though $X$ need not have zero total component. The first two frame derivatives vanish, giving the other initial pairing bounds.

For $c_\theta(u)=G(-V,p_\theta)>0$, we also have
\bel{eq:elephant-longitudinal}
 d_0=mc_\theta+\Obig(Le^{-L}),\qquad
 \frac{h_0}{d_0}=\eta+
 \frac{G(-V,\del_u p_\theta)}{c_\theta}+\Obig(L^2e^{-L}).
\ee
The angular coordinate of $\omega_0$ is that of the null direction $p_\theta$ at $P_y$, up to $\Obig(L^2e^{-L})$. These errors have the same size in the $C^1$ parameter norm. In the limit the map~\eqref{eq:elephant-joint-initial} is triangular: the first component depends only on $\theta$ and has derivative bounded away from zero, and the second component has $\eta$-derivative one. The angular derivative is bounded away from zero uniformly in $y$, since $P_y$ lies in a fixed compact subset of the timelike hyperboloid and $p$ is a regular arc. The limiting triangular map has a uniform lower Lipschitz bound on a small rectangle: the difference of the first components controls the difference of the angles, and the difference of the second components then controls the difference of $\eta$. The $C^1$ error, integrated on segments in the rectangle, is smaller than half this lower bound for large $L$. This proves the claimed rank and injectivity.
\end{proof}

\paragraph{Projection and a joint density.}
The normalization by $d_0$ in~\eqref{eq:elephant-joint-initial} is essential: a density bound for $h_0$ itself would in general cost a factor of order $L$. The two parameters distinguish a change of initial direction from a change of the longitudinal derivative at fixed leading direction. The exact two-parameter family is used only to prepare the law; the projected data need not be symmetric or depend on one coordinate.

\begin{proposition}[Joint distribution of the two initial coordinates]\label{prop:elephant-joint-law}
Fix $1<s_{\rm seed}<s<2$ and a common compact ball of centers in the interior of the projection domain. For each sufficiently large $L$ there exists a finite mixture of laws of projected vacuum data, each obtained from a seed law absolutely continuous with respect to its original conditioned Gaussian law, with the initial margins of Proposition~\ref{prop:elephant-two-parameters}. The mixture has a joint density in the coordinates~\eqref{eq:elephant-joint-initial} bounded independently of $L$ and the center, with respect to angular length times Lebesgue measure on the longitudinal coordinate. The same mixture applies to all centers, and the center may be sampled independently.
\end{proposition}

\begin{proof}
Fix $L$. The boundary projection of Theorem~\ref{thm:projection-Gevrey-boundary} fixes nearby exact vacuum data. At fixed input Gevrey radius and order $s_{\rm seed}$ the projection is analytic into $\mathcal X^m$ by the same theorem. We take $m$ large enough to reconstruct the velocity in $C^1$, uniformly over the compact set of centers at fixed $L$. Using the strict gap $s_{\rm seed}<s$ as in Proposition~\ref{cor:common-start}, we choose the neighborhoods small enough to preserve the initial bounds with strict margins in the norm of order $s$. This includes the transverse lower bound of size $L^{-2}$ and the future timelike condition; the neighborhoods are allowed to depend on $L$. The frame used for evaluation and the reference direction $P_y$ are fixed for the law at each center $y$, with the angular direction evaluated at this prescribed $P_y$ also after projection.

Subdivide the parameter rectangle into finitely many small equal rectangles of bounded aspect ratio subordinate to the projection neighborhoods. On each rectangle approximate the exact family, including its first parameter derivatives, by a finite Fourier translation of an independent Gaussian noise around the corresponding projection center. This approximation follows by periodic Gevrey extension and Fourier approximation, as in the proof of Proposition~\ref{lem:angular-patch-law}, using a cutoff with order strictly between $1$ and $s_{\rm seed}$. At fixed $L$ the approximation can be taken arbitrarily accurate in this fixed input Gevrey norm, including the first parameter derivatives, by Step~{\bf 2} of~\autoref{lem:martre-rank}. Indeed the cutoff extensions have uniform Fourier decay $C_L\exp(-c_L|k|^{1/s^\prime})$ with $1<s^\prime<s_{\rm seed}$, which dominates the growth of the input norm of a mode. The denominators $d_0$ are bounded below at fixed $L$; hence the reconstructed coordinate maps are arbitrarily close in $C^1$ on each rectangle. Restrict the noise, independently of the parameter, to a sufficiently small event of positive Gaussian probability. The resulting law stays in the corresponding initial event. The finite Fourier translations act on coordinates with positive Gaussian variance, so their laws, including the restricted noise and the average in the parameter, are absolutely continuous with respect to the original conditioned seed law.

Give each rectangle weight proportional to its area, and use uniform parameters in it. For each center and fixed noises the coordinate image differs from the exact image by at most a small multiple of the rectangle diameter in value and by less than half the lower Lipschitz constant in differential. The exact map in Proposition~\ref{prop:elephant-two-parameters} is uniformly bi-Lipschitz. Taking a square subdivision (or rectangles of uniformly bounded aspect ratio), the perturbed images thus have bounded overlap: the parameter rectangles of any images containing the same point must intersect a parameter ball of radius comparable to their common side length. The change of variables on each rectangle gives a uniform inverse Jacobian bound. Multiplication by the rectangle weight cancels the inverse area from its normalized uniform law. Summing and integrating in the noises gives the desired bound, uniformly in $y,L$. Positivity for this mixture transfers to at least one original conditioned projected law by absolute continuity, without a uniform lower bound on the Gaussian probability of the noise restriction.
\end{proof}

\subsection{Probability of first contacts with ridges and large cusp excursions}
\label{subsec:elephant-ridges}

We separate the geometric estimates from the distribution of the actual directions. We stop a trajectory at the first contact with a prescribed central ridge threshold or at the first failure of any of the competing tests (including the coefficient and continuation conditions below). The law of directions at a reached radius includes only the original mass of the paths reaching that radius. In particular it is not normalized by the probability of reaching that radius. At each fixed center $y$ we use $M_D$ for the restricted angular law based at $P_y$, as in~\eqref{eq:cone-at-cap-resolution}. The bounds are uniform in $y$ before integration in the center.

For the initial family of Proposition~\ref{prop:elephant-two-parameters}, the normalized initial position $P_y$ varies with the center but stays in a fixed compact subset of the chamber interior. At each center it is independent of the parameters before projection. The construction of the law allows the error $|\va(t_0,y)-\rho_0(y)P_y|$ to be made bounded uniformly. The ratio $\rho_0(y)/L$ is bounded above and below uniformly; we can decrease the initial ball once so that a common first dyadic interval $[cL,2cL)$ contains all initial radii. All comparisons with geodesics below are made at the prescribed $P_y$, not at a single position independent of $y$ without such an alignment.

\begin{proposition}[A probabilistic criterion for the geometric stops]\label{prop:elephant-ridge-bound}
Consider dimension $3$, with the square-root thickness of~\eqref{eq:rates-ridge}, or more generally a fixed power $1/2\leq\gamma<1$ in~\eqref{eq:single-ridge-law}. Assume the strictly increasing radial variable and the angular comparison at ridge contact in Proposition~\ref{prop:radial-ridge-comparison}, with error $\lesssim D^{-\chi}$ for some $\chi>0$, uniformly for the prescribed initial positions $P_y$. Suppose that the stopped angular laws satisfy
\bel{eq:elephant-cap}
 M_D(D^{-\chi}\min(1,L/D))\leq M_L,
 \qquad D=2^jcL,\quad j\geq0 .
\ee
Then one has
\bel{eq:elephant-ridge-rate}
 \mathbb P(\text{first failure is a ridge contact})
 \lesssim M_L\big(L^{-(1-\gamma)/(1+\gamma)}+L^{-\chi}\big).
\ee
If a separate position bound~\eqref{eq:position-growth} is tested, assume a comparison with bounded hyperbolic error and phase also at its first contact. The probability of this stop before the competing stops is at most $C_\delta M_L L^{-2\delta}$, provided the stopped cap estimate holds at radius $\min(1,L/D)$.
\end{proposition}

\begin{proof}
The first estimate is the dimension-three case of Proposition~\ref{prop:radial-ridge-comparison}. On each radial interval the possible comparison directions belong to its enlarged set of directions toward a ridge, and the cap estimate~\eqref{eq:elephant-cap} converts its angular length into an upper bound for the mass. Constants are uniform for the compact set of base points. The resulting geometric series gives~\eqref{eq:elephant-ridge-rate}.

For the position test, if $\va_{\rm tot}^{\rm unit}\geq D^{2\delta}$ at a contact, bounded hyperbolic error implies that the total component of the comparison position is also at least a constant times $D^{2\delta}$. The logarithm of this component is $1$-Lipschitz in hyperbolic distance. In dimension $3$ the chamber has a cusp with area above total component $H$ bounded by $C/H$ by~\eqref{eq:chamber-cusp-volume}. Only the comparison ray is extended beyond a possible stop. Applying~\eqref{eq:cone-occupation} with $\ell=1$ for a bounded phase interval and averaging over angular caps of radius $\min(1,L/D)$ gives a set of directions of length $\lesssim D^{-2\delta}$. Indeed the comparison position moves by at most a bounded distance under such an angular averaging. The smoothed angular density is bounded by $CM_L$. Summing $CM_L D^{-2\delta}$ over dyadic radial intervals proves the claim. The same proof applies to a contact on the ball if the deterministic spatial comparison yields a fixed positive fraction of the central threshold at the center.
\end{proof}

\paragraph{Control of the concentration at arbitrarily late radii.}
The initial density bound of Proposition~\ref{prop:elephant-joint-law} does not imply~\eqref{eq:elephant-cap} at arbitrarily late radii. One possible sufficient condition can be expressed in terms of the increments $\Delta_D=\omega_{2D}-\omega_D$ of the corrected direction introduced in Section~\ref{sec:angular-distribution}. At fixed $\eta$ and center, holding the noises of all rectangles fixed, suppose that $\omega_{cL}=\omega_0$ and that the initial directions have uniform lower Lipschitz bound $c_*>0$ in the angular parameter $\theta$. A bound of the form
\bel{eq:elephant-angular-input}
 |\Delta_D(\theta)-\Delta_D(\widetilde\theta)|
 \leq a_D|\theta-\widetilde\theta|,
 \qquad \sum_{D\geq cL} a_D\leq c_*/2 ,
\ee
for any two histories reaching the indicated end of the interval, would yield
$|\omega_D(\theta)-\omega_D(\widetilde\theta)|\geq(c_*/2)|\theta-\widetilde\theta|$ on all reached intervals. This follows by adding the differences of increments and the initial lower Lipschitz estimate. The inverse image of a cap of radius $r$ then has parameter diameter at most $4r/c_*$. Integrating the uniform parameter law with respect to the other variables gives $M_D(r)\lesssim1$, at every scale. The same reasoning works if the initial bound and~\eqref{eq:elephant-angular-input} are proved after the finite subdivision and the middle-rectangle restriction used in Step~{\bf 6} of the proof of~\autoref{prop:angular-increment-comparison}; the estimates must include pairs in different rectangles.

\paragraph{Connecting two parameters up to a competing coefficient stop.}
The alternatives in~\eqref{eq:rolling-coefficients} admit an interpolation argument using only the values of the fields. We describe its precise range. Fix the center, the other parameters and the noises. Suppose that the prepared data can be joined in the weaker class by piecewise differentiable initial paths of length at most $C L^m|\theta-\widetilde\theta|$ in the initial norm of Proposition~\ref{prop:three-uniform-variation}. The exponent $m$ is fixed. The following argument requires estimates for the weaker class only up to its own first stop.

\begin{lemma}[Comparison up to the end of a radial interval]\label{lem:elephant-buffer}
Let $D\geq cL$ be a dyadic radial scale. On the regular intervals of the weaker class assume the following properties.
\begin{itemize}
\item The initial radius lies in the common first shell, $\rho^2\asymp 2+t$, and $\partial_t\rho^2$ is bounded below by a positive constant. The geometry is that of the prescribed doubled balls. Finite-time continuation and continuous dependence hold until a tested margin is lost.
\item Each possible first stop in the weaker class is given by the vanishing of one of finitely many continuous gaps. On the stronger histories the gaps are at least $cD^{-m}$ up to $2D$. In normalized coordinates on the balls and at equal interpolated radii, the gaps are Lipschitz along the initial paths with constant at most $C D^m e^{C D^b}$ per unit initial length. Here $0<b<a$. One may increase $m$ in these assumptions.
\item On a regular path reaching $2D$ the increment of the direction has derivative bounded by $C e^{-\sigma D^a+C D^b}$ per unit initial length, and on each stronger history its modulus is at most $C e^{-\sigma D^a}$, with $\sigma>0$.
\end{itemize}
Then the estimate~\eqref{eq:elephant-angular-input} holds for any two stronger histories reaching $2D$, with $a_D=C'e^{-\sigma' D^a}$ for some $\sigma'>0$, provided $L$ is sufficiently large.
\end{lemma}

\begin{proof}
For parameter distance at least $e^{-\sigma D^a/2}$ use the two absolute estimates. Otherwise compare the path at radii given by $\rho^2=(1-v)\rho_0^2+v(2D)^2$, $0\leq v\leq1$, with the actual $\rho_0$ of each datum. Up to the supremum of common regular interpolation values, the variation of each gap from the first endpoint is bounded by
\be
 C L^m D^m \exp(-\sigma D^a/2+C D^b)< cD^{-m}/2 .
\ee
Thus no intermediate solution can reach its weaker threshold. The time is bounded by $CD^2$. At a last common interpolation value each solution extends by the finite-time continuation assumption and strict radial increase. Continuous dependence and a finite covering of the compact parameter path give a common extension if this value is less than one, and give the terminal traces at one. Integration of the increment derivative along the full path proves the estimate after decreasing $\sigma'$. The sum of the resulting constants tends to zero as $L$ increases.
\end{proof}

For the coefficient alternative, write $z_A=w_A\cdot\va$, $F=\fsub(\vatot)$, $b_{\rm s}=e^{-\hstop}$ and, for $0<\vartheta<1$, use the gap
\bel{eq:elephant-gap}
 \max\Bigl\{\min_A(\vartheta|C_A|-b_{\rm s}),
 \ \max_A\min\bigl(\vartheta|C_A|-b_{\rm s},\vartheta F-z_A\bigr)\Bigr\}.
\ee
Its nonnegativity is precisely the strengthened coefficient alternative. If it is nonnegative for $\vartheta_1<\vartheta_2<1$, its value for $\vartheta_2$ is at least
$(\vartheta_2-\vartheta_1)\min(b_{\rm s}/\vartheta_1,F)$, by keeping the same successful alternative. This is an inverse polynomial margin for the rates of Section~\ref{sec:development}. Absolute values, finite maxima and minima, and the infimum over a fixed closed unit ball preserve a common Lipschitz bound. Thus a change of the active label does not require differentiating the label, and no lower bound for an inactive coefficient is introduced.

To check the Lipschitz hypothesis for this gap, differentiate the interpolated radius identity. If primes denote path derivatives at fixed time, the derivative of the hitting time is $((1-v)(\rho_0^2)'-(\rho^2)')/\partial_t\rho^2$. Under the polynomial field bounds and Proposition~\ref{prop:three-uniform-variation}, it costs at most a polynomial times $\exp(CD^{2\delta}\log D)$. Spatial evaluation at $\exp_y(2r(t)z)$ for a unit-ball variable $z$ adds only the time derivative of the radius times a bounded differential of the spatial exponential map and the polynomial spatial gradient. The chain rule gives the same estimate for~\eqref{eq:elephant-gap} when the first time derivatives of the fields and rates have polynomial bounds. For $2\delta<1/3$ this is covered by any $2\delta<b<a=1/3$. The argument applies to the geometric gaps with the same regularity. It does not give a Lipschitz estimate for an arbitrary supremum of high Gevrey orders. Such a test must be improved by the deterministic argument or treated separately.

For the last hypothesis of Lemma~\ref{lem:elephant-buffer}, it suffices to have a corrected direction whose time derivative and mixed time and parameter derivative cost $C e^{-\sigma D^a+C D^b}$ on the shell, with the mixed derivative measured per unit initial length. Indeed, differentiating the integral of the time derivative adds only two endpoint terms, each multiplied by the corresponding hitting-time derivative. The initial lower endpoint is fixed on the first shell. Polynomial losses and $e^{C D^b}$ are absorbed by decreasing $\sigma$. An absolute estimate follows from the unvaried derivative and the duration. Thus the comparison across separated surviving branches reduces to estimates on a single regular history with weaker margins. In particular no count of angular branches is needed under these hypotheses.

\begin{remark}[Deterministic estimates needed for the angular comparison]
\label{rem:elephant-angular-gap}
Propositions~\ref{prop:unfolded-cap}, \ref{prop:phase-comparison} and~\ref{prop:angular-increment-comparison} concern dimensions $4\leq n\leq9$. In dimension three a parameter segment joining surviving solutions can cross a branch where a wall coefficient becomes small. A derivative estimate on each separate branch gives no bound on the number of such branches. For logarithmic ridge thickness we shall use the uniform first variation in Proposition~\ref{prop:three-uniform-variation} and the bounds for the two logarithms to continue the intermediate solutions up to weaker levels. Proposition~\ref{prop:lamantin-concentration} below establishes the pair comparison up to a continuous test on the number of returns.
\end{remark}

There is a useful finite-scale consequence of the initial density estimate even without the pair comparison. Suppose that a corrected direction in dimension $3$ satisfies an absolute drift bound $|\omega_D-\omega_0|\leq C e^{-\sigma L^a}$ with $\sigma,a>0$ uniformly on the stopped paths. On shells $D\leq L\exp(\sigma L^a/(2(1+\chi)))$, one has $r_D=D^{-\chi}\min(1,L/D)\gtrsim L^{-\chi}e^{-\sigma L^a/2}$, so for large $L$ the inverse image of a cap of radius $r_D$ is contained in an initial cap of radius $2r_D$. The initial angular density therefore bounds $M_D(r_D)$ uniformly on these shells. Proposition~\ref{prop:elephant-ridge-bound} gives the claimed ridge rate for their contribution. This observation is conditional on the absolute drift estimate in dimension $3$ and does not treat the later shells; it explains why the remaining problem is a uniform control of concentration rather than just smallness of the accumulated absolute drift.

Alternatively, if a bound for the stopped law of the actual normalized positions on the relevant bands is available, Corollary~\ref{cor:three-ridge} gives the square-root rate $\mathbb P(\sigma<+\infty)\lesssim K_L L^{-1/3}$ under its density hypothesis. This is a separate route; it does not follow from the initial two-dimensional density of Proposition~\ref{prop:elephant-joint-law}.

\subsection{Small products and persistence of the individual wall coefficients}
\label{subsec:factor-test}
\label{sec:wall-persistence-three}

\paragraph{The product in the reflection model.}
We use $S=\vS_1{}^2=2C_2$, $T=\vT^1{}_{23}=2C_1$ and the corrected product in~\eqref{eq:corrected-product-three}. At selected free times, this product satisfies $ST=(ST)^{\rm reg}+2h$, where $h=G(-V,X)$ and $X=\ve_3\vb$. The protected coefficient $C_3$ is treated separately by Proposition~\ref{prop:wall-variation-before-stop}. Under the rapidly decreasing free flight and differentiated reflection errors, the pairings $G(\ehat_j\vb,\ehat_k\vb)$ change by a total of size $o(L^{-2})$ on the regular stopped histories, provided the counts, derivative bounds and constants have the uniform polynomial growth required in Proposition~\ref{prop:rolling-transverse-velocity}. The initial bound~\eqref{eq:three-transverse-start} and the small change of the frame then preserve $G(X,X)\geq cL^{-2}$. These are deterministic requirements on the stopped interval, not conclusions of the following reflection model.

\begin{proposition}[Small products for a fixed sequence of reflections]\label{prop:three-longitudinal-slice}
In the solid reflection model let $\vb_0$ be a nonzero future null velocity, with $G(\vb_0,X_0)=0$ and $G(X_0,X_0)\geq c>0$. Fix an alternating itinerary at walls $1,2$ and reflect both vectors by the same products of reflections. Write $d_j=G(-V,\vb_j)$, $h_j=G(-V,X_j)$, and keep the corrected product constant along each reflected trajectory, so that $P_j=P_0+2(h_j-h_0)$.

Vary $X_0$ by $\theta\vb_0/d_0$, keeping $\vb_0,P_0$ fixed. If the parameter has density at most $A$ on $[-B,B]$ and no mass outside it, then for any $0<\epsilon\leq1$ and $0<\lambda<1$ one has
\bel{eq:elephant-fixed-itinerary}
 \mathbb P\big(\exists j:\ d_j\leq\lambda d_0,\ |P_j|\leq\epsilon\big)
 \leq C A\epsilon/(1-\lambda),
\ee
where $C$ depends on $c,B$ and an upper bound for $|P_0-2h_0(0)|$ but not on the length of the itinerary.
\end{proposition}

\begin{proof}
The Lorentzian conditions on $X_0$ are preserved by the longitudinal variation. Applying the same reflection products gives $h_j(\theta)=h_j(0)+\theta d_j/d_0$, hence $P_j(\theta)=P_j(0)-2\theta(1-d_j/d_0)$. At the indicated indices its slope has absolute value at least $2(1-\lambda)$. If $|P_j(\theta)|\leq\epsilon$ for any allowed parameter, then $2|h_j(0)|\leq 1+|P_0-2h_0(0)|+2B$, since $d_j\leq d_0$. The quadratic identity following~\eqref{eq:two-wall-backward-fit} is exact from the first cut. At the first visit the sum $|a_1|+|\delta_N|$ of the moduli of the first and second differences is bounded away from zero by the transverse lower bound as in Step~{\bf 1} of~\autoref{prop:count-small-product}. Step~{\bf 2} therefore bounds the number of such indices independently of the length. No count of passages in a time interval is needed to sum errors here. Each sublevel interval has length at most $\epsilon/(1-\lambda)$; multiplying by the density bound and summing proves~\eqref{eq:elephant-fixed-itinerary}.
\end{proof}

The family constructed above also admits an explicit calculation without imposing $d_j\leq\lambda d_0$. This calculation concerns the ideal reflection model based on the leading null velocities; it does not neglect the small initial root in the actual Einstein evolution without an error estimate.

\begin{proposition}[Longitudinal slices of the two-parameter reflection model]\label{prop:elephant-model-slice}
Fix $y$, the angular parameter $\theta$, and the ideal initial position in~\eqref{eq:elephant-seed}. Use the leading null velocity $mp_\theta$, its derivative $m(\del_u p_\theta+\eta p_\theta)$, and the leading momentum-compatible initial product obtained from~\eqref{eq:elephant-momentum} by replacing $b$ by $b_0$. Freeze the corrected product along each ideal trajectory. Then the itinerary as a function of the radial variable is independent of $\eta$. For a reflected passage in this itinerary, the rescaled product $e^{-\eta u}P_j$ is affine in $\eta$, with derivative at most $-c/L$ for a fixed $c>0$. In particular the length of the set $\{|P_j|\leq\epsilon\}$ in the fixed longitudinal parameter interval is at most $CL\epsilon$.

On each alternating sequence at walls $1,2$, the union of such sets over all its selected indices has length at most $C_L\epsilon$. The constant is independent of the sequence length if the uniform bounds for the count in Proposition~\ref{prop:count-small-product} hold for the unperturbed model on that sequence. It may depend on $L$ and on its transverse lower bound.
\end{proposition}

This sublevel estimate does not require the longitudinal parameter to preserve the total initial velocity at all the spatial centers. Its normalization costs a factor of order $L$, which must be taken into account in any probability estimate for the actual product. For an ideal model on a fixed radial block with a uniform bound on the number of visits to wall $3$, the same argument gives the corresponding bound for the block by splitting it at these visits. We do not infer a uniform bound on the number of all such visits over infinite time.

\begin{proof}
Write $m=e^{\eta u}m_0$, with $m_0=\lambda(\theta)/L$. For this fixed spatial point, multiplying the initial null velocity by $e^{\eta u}$ changes the time parametrization of the solid trajectory but neither its geometry nor the sequence of reflections ordered by radius. Let $U_j$ denote the product of its first $j$ reflections, and write $c_j=G(-V,U_jp_\theta)$ and $z_j=G(-V,U_j\del_u p_\theta)$. Thus
\be
 h_j=m(z_j+\eta c_j),\qquad
 P_0=2\kappa Lm(p_{\theta,1}-p_{\theta,2})
     +2m\big(\del_u p_{\theta,3}+\eta(p_{\theta,3}-1)\big).
\ee
Here the initial torsion is $T=1$. Consequently the frozen-product identity gives
\bel{eq:elephant-model-affine}
 e^{-\eta u}P_j=
 2\kappa Lm_0(p_{\theta,1}-p_{\theta,2})
 +2m_0(\del_u p_{\theta,3}+z_j-z_0)
 +2m_0\eta(p_{\theta,3}-1+c_j-c_0).
\ee
The sign of the incoming normal velocity at a reflected passage makes $G(-V,U_jp_\theta)$ nonincreasing at walls $1,2$, and it is unchanged at wall $3$, since $w_3\cdot V=0$. Hence $0<c_j\leq c_0$. The slope in~\eqref{eq:elephant-model-affine} is at most $-2m_0(1-p_{\theta,3})\leq-c/L$ and its absolute value is at most $C/L$. This proves the length estimate for each index on the compact parameter interval, since $e^{-\eta u}$ is bounded there. Notice that differentiating $P_0$ is essential for obtaining this sign.

If $|P_j(\eta)|\leq\epsilon\leq1$ for any allowed $\eta$, the value $P_j(0)$ stays in a fixed bounded interval by the upper slope bound. The initial corrected product at $\eta=0$ is bounded, so the corresponding $h_j(0)$ lies in a bounded interval as well. The transverse Lorentzian square of $X$ in this unperturbed model is positive of order $L^{-2}$ and remains invariant under each reflection. Proposition~\ref{prop:count-small-product} bounds the number of these indices on one alternating sequence, under the stated uniform hypotheses, and summation of the length estimates proves the claim.
\end{proof}

\paragraph{A variation of the initial product with fixed ideal trajectory.}
There is another choice of parameter which removes the factor $L$ in the preceding length bound. Introduce two small independent offsets $v_1,v_2$ and let $\kappa$ range over a small interval on which the strict sign condition holds. In~\eqref{eq:elephant-seed} replace the initial position by
\bel{eq:elephant-offset}
 \va=L(1+v_1+\kappa u,2+v_2-\kappa u,3-v_1-v_2).
\ee
Keep $m,p_\theta$ unchanged. The momentum calculation is identical. In the scalar constraint the three exponential wall factors are evaluated at the new heights and the spatial curvature term has the same polynomial coefficient with the exponential evaluated at the new exponents. Indeed the spatial slopes, the frame and the total exponent are unchanged. All these terms are $O(L^2e^{-cL})$ on a common small complex neighborhood since every initial height and $\va^1+\va^2$ are bounded below by a positive multiple of $L$ there in real part. The same simple-root argument, on a circle of radius $e^{-c'L}$ with $0<c'<c$, gives the two-parameter construction with these additional parameters. The initial comparisons persist by strictness. This extension uses the domain with boundary of Theorem~\ref{thm:projection-Gevrey-boundary} and permits changes of mean curvature.

For the calculation of the slope we work with the leading null data and the frozen corrected product. At a fixed center $y$ put $u=y^3$ and change variables to $v_1+\kappa u,v_2-\kappa u,\kappa$. This change has Jacobian one. With the first two new coordinates, $\theta$ and $\eta$ fixed, the geodesic, the reflected derivatives and every reflection time in radial coordinates are fixed. The variation of the product is therefore
\bel{eq:elephant-kappa}
 \frac{dP_i}{d\kappa}=2Lm(p_{\theta,1}-p_{\theta,2}),\qquad
 0<c\leq \bigl|dP_i/d\kappa\bigr|\leq C .
\ee
The derivative is the same at every index, including those after a crossing of wall $3$. It comes entirely from the initial shear. The parameter intervals on the new slices can have very small length. We integrate their original joint density without dividing by the length of a slice.

The same variation gives a joint density for four coordinates of the projected data. This will help distinguish the distribution at the initial time from that of a ray approximating an entire history.

\begin{lemma}[Position, direction and corrected product after projection]\label{lem:elephant-lift}
At the initial time use the normalized position $q=\va/\rho$ of the reconstructed data and the unit direction $v$ of the tangential projection of $\vb$ at $q$. Choose the sign of the unit normal $N$ to $q,v$ so that $G(X,N)>0$, where $X$ denotes the initial spatial derivative in the third reference direction. Put
\be
 A=L G(X,N),\qquad w=\frac{ST-2G(-V,X)}{A}.
\ee
Under the projection hypotheses of Proposition~\ref{prop:elephant-joint-law}, one can prepare a finite mixture as there with $A,w$ in fixed compact subintervals of $(0,\infty)$. At every center the joint law of $(q,v,N,w)$ has uniformly bounded density with respect to Liouville measure, counting measure on the two signs and Lebesgue measure in $w$.
\end{lemma}

\begin{proof}
Fix $\eta$ and the center. For the leading data the two shifted offsets determine $q$ with smooth inverse given by the first two components of $6q/q_{\rm tot}$ after subtraction of $1,2$. At fixed $q$ the direction determines $\theta$ with bounded inverse derivative by regularity of the arc. Since $p_\theta$ is null and perpendicular to $\partial_u p_\theta$, the latter vector is a multiple of $p_\theta$ plus a multiple of $N$. Its squared length is $|\partial_u p_\theta|^2$ since its total component vanishes. Thus $A=Lm|\partial_u p_\theta|$ is bounded above and away from zero and is independent of $\kappa$ in the shifted coordinates. The last derivative is $2Lm(p_{\theta,1}-p_{\theta,2})/A$ by~\eqref{eq:elephant-kappa}. The initial $T=1$ and the strict shear margin give the bounds on $w$ since $X=O(L^{-1})$.

In local coordinates the triangular map has a uniform lower Lipschitz bound on a sufficiently small box by successive inversion. The shift of offsets and its inverse are uniformly bounded linear maps. The exponentially small correction to the null data preserves the lower bound in view of the parameter derivative estimates, even after multiplication by $L$. For fixed $L$ we repeat the finite Fourier approximation and projection of Proposition~\ref{prop:elephant-joint-law} in all five parameters. The maps of the four coordinates at fixed $\eta$ can be made uniformly close in $C^1$ to the exact maps on each small box, simultaneously for all centers. Here the tangential projection stays nonzero and the normal sign is locally constant in an oriented chart. The required accuracy may depend on $L$.

Use mixture weights proportional to the five-dimensional volumes of the boxes in a disjoint subdivision and uniform parameters within each box. For each allowed noise realization the change of variables at fixed $\eta$ has bounded inverse Jacobian. To avoid a multiplicity loss from separate translations, choose their errors in value smaller than a fixed small multiple of the least side length in a regular grid subdivision. Preimages of the same point in different boxes at this $\eta$ then lie within that side length of one another by the global lower Lipschitz bound of the exact family. Only a bounded number of grid boxes can contribute, even with separate choices of noise in each. Integrating the resulting bound in the noises and $\eta$ proves the claim.
\end{proof}

We return to the leading null data and the frozen corrected product. In this model the initial direction determines the entire geodesic.

\begin{proposition}[The mass of small products on an entire radial interval in the solid billiard]\label{prop:elephant-whole}
Use a bounded probability density on a fixed small parameter box for $(v_1,v_2,\kappa,\theta,\eta)$ as above. Write $s_{\rm r}=\log(\rho/\rho_0)$ for hyperbolic length along the solid ray. In any interval $k\leq s_{\rm r}<k+1$, $k\geq0$, include the initial value on the interval and the values after all reflections there. For $0<\varepsilon<1/2$ one has, uniformly in $k,L$ and the center,
\bel{eq:elephant-logcost}
 \mathbb P\bigl(\min_i |P_i|\leq\varepsilon\bigr)
 \leq C\varepsilon(1+|\log\varepsilon|).
\ee
Consequently the probability of any loss of the product threshold $\varepsilon(1+k)^{-1-\zeta}$ over all these intervals is at most $C_\zeta\varepsilon(1+|\log\varepsilon|)$ for every $\zeta>0$.
\end{proposition}

\begin{proof}
At fixed $\eta$ the two shifted offsets give local coordinates for the initial normalized position on the unit hyperboloid. Indeed normalization on the plane of total component six has inverse $P\mapsto 6P/P_{\rm tot}$. At fixed position the arc gives a regular angular coordinate, with derivative bounded away from zero. Thus in position, unit tangent direction and $\kappa$ the joint mass is bounded by a constant times hyperbolic Liouville measure times Lebesgue measure in $\kappa$, uniformly also before integrating in $\eta$. We use the finite invariant measure of the unit tangent bundle of the chamber, normalized to one. Invariance follows from geodesic Hamiltonian transport on the unit energy surface and unfolding by isometries, with the singular trajectories through vertices or tangent to a side discarded as null sets. This measure concerns the auxiliary solid rays.

Let $H$ be the maximum total component of the unit position on the interval. Its tail under the invariant measure is at most $C/h$ for $H>h\geq1$ by~\eqref{eq:chamber-cusp-volume} and the unit Lipschitz bound on the logarithm of the total component. There are at most $C(1+H)$ reflections in unit length. To see this, a segment starting below a fixed large height stays in a compact region and meets a uniformly bounded number of sides by local finiteness of the unfolded tiling and compactness. Starting sufficiently high, the entire segment stays in the cusp. In the upper half-plane coordinates of Section~\ref{sec:linearized-transversality} the unfolded sides there are vertical lines spaced by $1/2$. The imaginary coordinate is comparable to the total component, and the horizontal displacement is at most $CH$ by unit hyperbolic speed. The horizontal coordinate is monotone, so this bounds the count.

By~\eqref{eq:elephant-kappa}, the union of the excluded intervals in $\kappa$ has length at most $C\min(1,\varepsilon(1+H))$. Integrating with the tail estimate gives~\eqref{eq:elephant-logcost} by splitting at $H=1/\varepsilon$. Summation over $k$ proves the last assertion. In particular this argument integrates over all itineraries without first fixing a bound for their number.
\end{proof}

\paragraph{Sublevel intervals for the evolving product.}
For a scalar parameter on a smooth branch of the projected data let $t_i(\theta)$ be the observation time of a selected entrance or exit. We differentiate the value at this varying time to obtain
\bel{eq:elephant-moving-entrance}
 \frac{d}{d\theta}(ST)(t_i(\theta),\theta)
 =\partial_\theta(ST)(t_i(\theta),\theta)
   + t_i'(\theta)\partial_t(ST)(t_i(\theta),\theta).
\ee
If one uses the rescaled product of~\eqref{eq:elephant-model-affine}, its derivative must also include the derivative of the rescaling. The time correction for the unscaled quantities is estimated in Lemma~\ref{lem:lamantin-displacement} below. In the next result we allow different reflection sequences on distinct branches and keep the original mass of every stopped history.

\begin{lemma}[A criterion for the mass of small products]\label{lem:elephant-slice-mass}
Consider a joint law in the coordinates of the Gaussian disintegration~\eqref{eq:conditional-seed-slice}, or the analogous disintegration of a finite mixture of such laws. Fix the variables other than one scalar parameter and write $f_L$ for its joint density as in that formula. In the dyadic time interval $2^j\leq 2+t<2^{j+1}$, suppose the observations for which $|ST|\leq\epsilon_j\leq1$ can be covered by measurable families of intervals $I$ of positive finite length, each associated with one observation. On an interval suppose that the observation exists, its product $F_I$ is continuously differentiable, and
\bel{eq:elephant-slice-input}
 |I|\inf_I|F_I'|\geq\sigma_j>0,\qquad
 |I|\operatorname*{ess\,sup}_I f_L\leq B_j\int_I f_L(\theta)\,d\theta .
\ee
Suppose that the number of these intervals containing any parameter is at most $N_j$ almost everywhere with respect to the parameter law. If $B_j,\sigma_j,N_j$ are uniform in the other variables, the probability of at least one such observation is bounded by
\bel{eq:elephant-slice-cost}
 \mathbb P(\text{a selected product on the block has modulus }\leq\epsilon_j)
 \leq 2N_j B_j\sigma_j^{-1}\epsilon_j .
\ee
The estimate also bounds the expected number of observations below the threshold when the covering includes each such observation.
\end{lemma}

\begin{proof}
On almost every slice, the intervals of positive mass are countable. Indeed, integrating the overlap bound on any finite subfamily bounds the number of its members of mass at least $1/m$ by $mN_j$ times the slice mass. The interiors of the null intervals have a countable subcover, and the remaining endpoints belong to the countable set of endpoints of components of this open union. Thus these intervals together have zero mass. On a connected interval the derivative has fixed sign and modulus at least $\sigma_j/|I|$. Hence the parameter length on which $|F_I|\leq\epsilon_j$ is at most $2\epsilon_j|I|/\sigma_j$. Multiply by the essential supremum of $f_L$ and apply the second inequality in~\eqref{eq:elephant-slice-input}. Summing the resulting bounds and using the multiplicity hypothesis gives
\be
 \int\sum_I \mathbf1_{\{|F_I|\leq\epsilon_j\}\cap I} f_L
 \leq 2B_j\sigma_j^{-1}\epsilon_j\sum_I\int_I f_L
 \leq 2N_j B_j\sigma_j^{-1}\epsilon_j\int f_L .
\ee
The countable sums and integration in the other variables are justified by Tonelli's theorem. For a law normalized at the initial event, the last integral averaged over the other variables equals one, and no new normalization is made at the observation time.
\end{proof}

The count of Proposition~\ref{prop:count-small-product} can be used to bound $N_j$ if the intervals for a fixed observation have disjoint interiors and throughout them $|h|\leq (M+1)/2+1$ with $|(ST)^{\rm reg}|\leq M$. This also requires the bound on visits to wall $3$ in the dyadic interval and the positive lower bound for $G(X,X)$ on the stopped histories. The count alone does not give the first or the second inequality in~\eqref{eq:elephant-slice-input}. In particular intervals cut at a competing stop may be very short, and the normalization in the Gaussian coordinate must not be inferred from the ideal model's slope.

When the quantity $N_jB_j/\sigma_j$ is bounded by $A_L$ uniformly in $j$, the choice
\bel{eq:elephant-product-threshold}
 m_j=\epsilon(1+j)^{-1-\zeta},\qquad 0<\zeta<1,
\ee
gives an exceptional probability bounded by $2A_L\epsilon\sum_{j\geq j_0}(1+j)^{-1-\zeta}$, where $j_0$ is the initial dyadic time index. If the interval criterion holds uniformly for all thresholds in $(0,1]$, it also yields a bound on the expected sum of $\log^+(1/|ST|)$ at the selected observations on the block: apply~\eqref{eq:elephant-slice-cost} to the number of observations below $e^{-v}$ and integrate in $v\geq0$. The resulting bound is $2A_L$. It is a bound per block, not a summability statement over the entire history.

\paragraph{The individual factors.}
At any observation with nonzero product define $R=\max(|S/T|,|T/S|)$. Algebraically,
\bel{eq:elephant-individual}
 \min(|S|,|T|)=\sqrt{|ST|/R}.
\ee
In particular the two lower bounds $|S|,|T|\geq 2e^{-\hstop(t)}$ are equivalent to $R\leq |ST|e^{2\hstop(t)}/4$. Under the logarithmic stop rate of~\eqref{eq:rates-ridge}, $e^{\hstop(t)}\asymp 1+j$ on the $j$th time block. The product threshold~\eqref{eq:elephant-product-threshold} then implies the two lower bounds, with a prescribed strict margin, if
\bel{eq:elephant-ratio-target}
 \big|\log|S/T|\big|
 \leq (1-\zeta)\log(1+j)+\log(c\epsilon)
\ee
for a sufficiently small constant $c>0$ depending on the margin. This condition is only useful from a block where its right-hand side is nonnegative. It does not establish the bounds at early times, which must be checked separately. For a different admissible stop rate in the final deterministic argument, the condition to use is the identity~\eqref{eq:elephant-individual} rather than the specific logarithmic choice.

The required bound for the ratio involves signed changes through successive alternations. Within an alternating sequence, write $P_i=(ST)_i$, let $\epsilon_i=1$ at wall $1$ and $-1$ at wall $2$, and denote the approximately preserved factor by $D_i=T$ at wall $1$ and $D_i=S$ at wall $2$. At selected nonzero products the exact identity of Section~\ref{subsec:two-wall-count} reads
\bel{eq:elephant-ratio-identity}
 \log\Bigl|\frac{S_kT_0}{T_kS_0}\Bigr|
 =\sum_{i=1}^k\epsilon_i\log\Bigl|\frac{P_i}{P_{i-1}}\Bigr|
 -2\sum_{i=1}^k\epsilon_i\log\Bigl|\frac{D_i^+}{D_i^-}\Bigr|.
\ee
The second sum is bounded by summable relative errors when the preserved factors have their prescribed lower bounds at entry. The contribution at wall $3$ has a summable dyadic bound under the estimates of Section~\ref{subsec:ratio-across}; this also requires the lower margins up to the observation. The signed sum of the first terms across different alternations remains to be controlled. Formula~\eqref{eq:global-ratio-cubic} is useful for this purpose: with the smooth extension of the logarithm it expresses the signed sum as a bounded difference and a cubic remainder, up to summable Einstein errors under its hypotheses. On one alternation the contribution from large products has a summable size as the product threshold increases. The local count gives no decay with the number of successive alternations, however, and the replacement by the actual logarithm leaves the signed increments at small products.

In particular, even a bounded expected contribution of the small-product logarithms per dyadic interval permits growth proportional to $j$ upon absolute summation. The desired bound~\eqref{eq:elephant-ratio-target} is logarithmic in $j$. Neither the count on a fixed itinerary nor the estimate~\eqref{eq:elephant-slice-cost} with bounded $A_L$ provides this missing improvement. One must estimate the signed cumulative quantity, prove its probabilistic maximal bound, or estimate directly the probability that a required individual factor becomes too small. The last approach avoids imposing a product and a ratio bound when the rolling condition~\eqref{eq:rolling-coefficients} only requires the active coefficient.

\paragraph{The observations at which the lower bounds are needed.}
We recall the two alternatives in~\eqref{eq:rolling-coefficients}. If one wall is sufficiently close, its own coefficient must be bounded below; away from all walls the lower bound is required for every wall. It is not necessary to impose lower bounds for both coupled factors throughout an isolated bounce. Conversely, testing the product only at the entrances without controlling the subsequent time at which both factors are needed is insufficient. Inside a bounce at either wall $1$ or $2$, the active factor changes by a discarded error. Its initial strict margin therefore persists if the discarded error is smaller than the available margin. At the exit the first alternative can still hold, since the switching height is at most $2\hsub/3\leq 2\fsub(\vatot)/3$. Testing both factors there prepares for the following free flight. Wherever the second alternative is necessary, both actual factors and the third wall must have the prescribed margins. For a passage interrupted before its exit we use~\autoref{lem:partial-product-three} at the observation itself. The detection argument in~\autoref{lem:lamantin-last-update} below explains when a previous completed exit suffices. The first possible failure in a flight or before exit must either be excluded deterministically by these estimates or included in the probabilistic observation test.

\paragraph{A simultaneous estimate for the factors in the solid billiard.}
We give a second application of the variation~\eqref{eq:elephant-kappa}. We use the ideal update preserving $T$ at wall $1$, $S$ at wall $2$, and both factors at wall $3$. Thus the factors are recovered from the successive products away from their zeros. We estimate the maximal growth of the ratio over the entire history. The resulting bound is adapted to a power of the radius. The logarithmic stop rate in~\eqref{eq:rates-ridge} is more restrictive.

\begin{proposition}[A lower bound for both factors on a large set of solid rays]\label{prop:elephant-solid-factors}
Under the law of Proposition~\ref{prop:elephant-whole}, fix any $\epsilon>0$. With probability tending to one as $L\to\infty$, at every selected time of the ideal model one has
\bel{eq:elephant-solid-factors}
 \min(|S|,|T|)\geq c_\epsilon \rho^{-\epsilon}.
\ee
The constants are uniform in the center. All conclusions concern the leading null data and frozen corrected product with the indicated factor updates.
\end{proposition}

\begin{proof}
\noindent{\bf 1.} \emph{A stationary comparison for the products.} Put $p=p_\theta$ and let $N$ be a unit spacelike normal to the plane of the initial unit position and the null ray $p$. At a reflection transport $N$ by the same reflection. Away from the reflection times it stays constant on each geodesic segment. Since $X_0=m(\partial_u p+\eta p)$ is perpendicular to $p$, we can write
\be
 X_0=(A/L)N+Bp,\qquad
 A=Lm|\partial_u p|\asymp1,\qquad |B|\lesssim L^{-1},
\ee
choosing the sign of $N$ accordingly. The bound for $B$ follows by compactness of the initial states. If $U$ is the product up to length $s_{\rm r}$ and $q,v$ are the current unit position and tangent, then $Up=-G(P_y,p)e^{-s_{\rm r}}(q+v)$, by the geodesic formula on the unfolded hyperboloid. Write $Q=P_0-2h_0$, $w=Q/A$. The normalized product therefore satisfies
\bel{eq:elephant-stationary}
 P_i/A=Z_i+E_i,\qquad Z_i=w+2G(-V,N_i)/L,\qquad
 |E_i|\leq C(1+H)e^{-k}/L
\ee
on the $k$th interval, where $N_i=UN$. Indeed the components of a unit tangent vector at $q$ are bounded by $Cq_{\rm tot}$ by a Lorentz boost. The parameter $w$ ranges in a fixed compact interval $[w_-,w_+]$ inside $(0,\infty)$ by positivity of the initial product and smallness of $h_0$. At fixed initial position, direction and $\eta$, the derivative of $w$ in $\kappa$ is bounded away from zero by~\eqref{eq:elephant-kappa}, since $A$ is fixed. Consequently the law of $(q,v,N,w)$ at the start is dominated by a fixed multiple of an invariant probability measure. This measure is normalized hyperbolic Liouville measure, with the two signs of the normal equally weighted and $w$ uniformly distributed on $[w_-,w_+]$. The lifted flow transports the normal by reflection and keeps $w$ fixed. The sign lift avoids any choice of orientation after folding.

\vskip.2cm
\noindent{\bf 2.} \emph{The cost on a unit interval.} Under the invariant measure let $F$ be the sum of the absolute changes of $\log|Z_i|$ at all reflections in the next unit interval. This is a measurable function of the lifted state, defined almost everywhere by~\eqref{eq:elephant-kappa}. We claim that
\bel{eq:elephant-cost}
 \int F\leq C(1+\log L)/L .
\ee
When $H\leq cL$ with $c$ small, all $Z_i$ are bounded away from zero. At contact the wall normal is perpendicular to the unit position and has Lorentzian squared length two. Its pairing with the transported unit normal is bounded by $\sqrt2$ by the Euclidean scalar product on the tangent space. Hence each increment of $Z_i$ costs at most $C/L$, and $F\lesssim(1+H)/L$. Integration up to $cL$ costs $C(1+\log L)/L$.

When $H>cL$ and $L$ is large, the whole interval lies in the cusp. Only walls $1,2$ occur and they alternate. The successive $Z_i$ are a quadratic polynomial in the integer index, including the starting value. Indeed $x_1+x_2$ is invariant and the incoming $x_A=w_A\cdot N$ increases by this constant at successive reflections, by Section~\ref{subsec:two-wall-count}. The differences of $G(-V,N)$ are these incoming values. The absolute value of the quadratic is monotone on a bounded number of pieces separated by its roots and stationary point. The sampled logarithms thus have total variation bounded by a constant times their range, including the jumps across those separating points. Constant and affine polynomials satisfy the same estimate. With $m_Z=\min_i|Z_i|$ we obtain
\be
 F\leq C\bigl(1+\log(1+H/L)+\log^+(1/m_Z)\bigr).
\ee
For each fixed lifted ray, uniform integration in $w$ bounds the probability of $m_Z<e^{-u}$ by $\min(1,C(1+H)e^{-u})$ since every $Z_i$ has slope one. Integration over $u\geq0$ bounds the mean logarithmic loss by $C(1+\log(1+H))$. Integrating over $H>cL$ using the $C/h$ tail proves~\eqref{eq:elephant-cost}.

\vskip.2cm
\noindent{\bf 3.} \emph{All prefixes simultaneously.} Denote the unit-time map of the lifted flow by $\mathcal T$. For $\lambda>0$ the invariant probability of
$\sup_{n\geq1}n^{-1}\sum_{k=0}^{n-1}F\circ\mathcal T^k>\lambda$
is at most $\int F/\lambda$. Indeed, let $M_n$ be the maximum of zero and the first $n$ partial sums of $F-\lambda$, with $M_0=0$. On $\{M_n>0\}$ one has $F-\lambda=M_n-M_{n-1}\circ\mathcal T$. Off this set the latter difference is nonpositive. Integrating on the set gives a lower bound $\int M_n-\int M_{n-1}\geq0$. Increasing $n$ proves the claim. By domination the exceptional probability for the prepared law is at most $C(1+\log L)/(\lambda L)$. Outside it the variation up to any time in the $k$th interval costs at most $\lambda(k+1)$ for the stationary products.

\vskip.2cm
\noindent{\bf 4.} \emph{Restoring the longitudinal term.} Fix $0<\nu<1/3$. Exclude on interval $k$ the events $1+H>L^\nu e^{\nu k}$ or $m_Z<L^{-\nu}e^{-\nu k}$. The first costs $O(L^{-\nu}e^{-\nu k})$. The second costs $O(L^{-\nu}e^{-\nu k}(1+\log L+k))$ by the same integration in $w$ and the same tail computation as in~\eqref{eq:elephant-logcost}. These costs sum to $o(1)$. On the complement, $|E_i/Z_i|\leq C L^{-1+2\nu}e^{-(1-2\nu)k}$, uniformly less than $1/2$ for large $L$. Replacing $\log|Z_i|$ by $\log|P_i/A|$ in every increment thus costs at most $C L^{-1+3\nu}e^{-(1-3\nu)k}$ on that interval, including the number of reflections. This is summable. The two-factor update gives an absolute change of $\log|S/T|$ equal to the absolute change of $\log|P_i|$ at either of the first two walls and zero at wall $3$. Hence
\be
 |\log|S/T||\leq C+\lambda(k+1),\qquad |ST|\geq cL^{-\nu}e^{-\nu k}.
\ee
By~\eqref{eq:elephant-individual} and $\rho\asymp Le^{k}$ on the interval, taking $\nu+\lambda<2\epsilon$ proves~\eqref{eq:elephant-solid-factors}. All exceptional bounds are uniform at fixed $\nu,\lambda$. No independence between the intervals has been used.
\end{proof}

\paragraph{Logarithmic bounds up to a growing radial length.}
The maximal estimate also gives a stronger bound over a finite range. Let $K=K(L)$ be a positive integer with $K=o(L)$. For every fixed $a>0$, with probability tending to one, simultaneously for $0\leq k<K$ and all observations in interval $k$ one has
\bel{eq:elephant-finite-log}
 \min(|S|,|T|)\geq c(2+k)^{-a}.
\ee
Indeed, use Step~3 with $\lambda=a\log(2+K)/K$. The exceptional mass is at most
$C K(1+\log L)/(aL\log(2+K))$, which tends to zero by splitting at $K=\sqrt L$. By Step~4 the total error in the logarithms is $o(1)$ outside a further set of vanishing mass. Each individual logarithm changes by at most the absolute logarithmic change of the product at each reflection. Since $\log(2+x)/x$ decreases for $x>0$, the loss through interval $k$ is at most $a\log(3+k)+o(1)$. The uniform initial margins give~\eqref{eq:elephant-finite-log} after adjusting $c$. In particular, if $2+t\asymp\rho^2$, taking $0<a<1$ gives a lower bound larger than any fixed multiple of $1/\log t$ for large $L$ on this range, since $(2+k)^a/(\log L+k)$ tends uniformly to zero. This argument does not allow $K$ to tend to infinity at fixed $L$.

\paragraph{Cancellation between successive reflections.}
In a long excursion into the cusp it is advantageous to estimate the change of the ratio before taking absolute values. In fact only the largest individual logarithmic change matters on an alternating sequence with an exactly quadratic product.

\begin{lemma}[Alternating changes of a quadratic product]\label{lem:elephant-alternating}
Let $z_i=f(i)\ne0$ for $0\leq i\leq m$, where $f$ is a real polynomial of degree at most two and $m\geq1$. Set $d_i=\log|z_i/z_{i-1}|$. For any consecutive set $I$ in $\{1,\ldots,m\}$ one has
\bel{eq:elephant-alternating}
 \Bigl|\sum_{i\in I}(-1)^i d_i\Bigr|\leq C\max_{i\in I}|d_i|
\ee
with a numerical constant independent of the coefficients, the length and the distances of the roots from the integers.
\end{lemma}

\begin{proof}
The derivative of $\log|f(x)/f(x-1)|$ has numerator
$f'(x)f(x-1)-f(x)f'(x-1)$ over $f(x)f(x-1)$. Away from at most four poles or excluded points and at most three zeros of a nonzero numerator, the function is monotone. An identically zero numerator gives constant pieces. Hence the integer samples split into a bounded number of monotone strings. On each, pairing consecutive terms bounds the alternating sum by the range plus one possible endpoint term. Summing proves~\eqref{eq:elephant-alternating}.
\end{proof}

\begin{proposition}[The logarithmic threshold over longer intervals]\label{prop:elephant-signed}
Under the assumptions of Proposition~\ref{prop:elephant-solid-factors}, let $K=K(L)$ be a positive integer with $K=o(L\log L)$. For any $1/2<a<1$, with probability tending to one as $L$ increases, one has at all the selected times in intervals $0\leq k<K$
\bel{eq:elephant-signed}
 \min(|S|,|T|)\geq c_a(\log L+k)^{-a}.
\ee
In particular when $2+t\asymp\rho^2$ both factors exceed any fixed multiple of $1/\log t$ on this range for sufficiently large $L$ outside the exceptional set.
\end{proposition}

\begin{proof}
\noindent{\bf 1.} \emph{The cost of a signed sum.}
Use the invariant law of Step~1 of Proposition~\ref{prop:elephant-solid-factors}. Let $J$ be the maximum absolute partial sum of the changes of $\log|Z_i|$ in a unit interval, counted with sign $+1$ at wall $1$, $-1$ at wall $2$ and zero at wall $3$. Include the empty sum. We prove
\bel{eq:elephant-signed-mean}
 \int J\leq C/L.
\ee
Below a fixed height the number of reflections is uniformly bounded and each change costs $C/L$. Above a sufficiently large fixed maximum height the entire interval lies in the cusp. By Lemma~\ref{lem:elephant-alternating} and the quadratic formula of Step~2 of that proposition, $J$ is at most a constant times the largest absolute logarithmic change. For $H\leq cL$ this again costs $C/L$, regardless of the number of reflections.

For $H>cL$ condition on the ray and its normal and integrate in $w$. At each reflection $|Z_i-Z_{i-1}|\leq C/L$ even at this height, by the tangent space estimate at contact. If the absolute logarithmic change exceeds $u>0$, the smaller modulus is at most $C/(L(e^u-1))$. Since both values have slope one in $w$, the probability that the maximum exceeds $u$ is bounded by
\be
 \min\Bigl(1,\frac{C(1+H)}{L(e^u-1)}\Bigr).
\ee
Integrating first up to $1+\log(1+C(1+H)/L)$ and then using exponential decay gives a conditional mean at most $C(1+\log(1+H/L))$. Its integral over $H>cL$ is $O(1/L)$ by the cusp tail bound. This proves~\eqref{eq:elephant-signed-mean}.

\vskip.2cm
\noindent{\bf 2.} \emph{The product at all times.}
Fix $0<\zeta<2a-1$. Exclude any interval $k\geq0$ on which
$m_Z<(\log L+k)^{-1-\zeta}$. Integrating the union bound in $w$ as in Proposition~\ref{prop:elephant-whole} bounds the total exceptional mass by
\be
 C_\zeta\sum_{k\geq0}\frac{1+\log(\log L+k)}{(\log L+k)^{1+\zeta}}
 \leq C'_\zeta\frac{1+\log\log L}{(\log L)^\zeta}.
\ee
We also discard the exceptional sets in Step~4 of Proposition~\ref{prop:elephant-solid-factors}. Hence $|P_i|\geq c(\log L+k)^{-1-\zeta}$ for every interval and the total cost of restoring the longitudinal term in the signed sums is $o(1)$.

\vskip.2cm
\noindent{\bf 3.} \emph{The ratio up to length $K$.}
Choose $0<b<2a-1-\zeta$. Apply the maximal inequality of Step~3 of Proposition~\ref{prop:elephant-solid-factors} to $J$ with threshold $\lambda=b\log(\log L+K)/K$. The discarded probability is at most
\be
 \frac{CK}{bL\log(\log L+K)}=o(1).
\ee
Indeed, for $K\leq L$ the denominator contains at least $\log\log L$ in addition to $bL$, and for $K>L$ it contains at least $\log L$. Since $\log(\log L+x)/x$ decreases for $x>0$ and large $L$, the absolute signed sum through any observation in interval $k<K$ is at most $\lambda(k+1)+o(1)\leq b\log(\log L+k+1)+o(1)$. The initial ratio is uniformly bounded above and away from zero. The exact update and~\eqref{eq:elephant-individual} therefore give
\be
 \min(|S|,|T|)\geq c(\log L+k)^{-(1+\zeta+b)/2}
 \geq c_a(\log L+k)^{-a}.\qedhere
\ee
\end{proof}

\paragraph{Errors in an alternating sequence of Einstein reflections.}
The quadratic argument has a deterministic version at the free times of Section~\ref{subsec:two-wall-count}. Let $P_i=(ST)_i$ for $0\leq i\leq m$. With the defects $\varepsilon_i,r_i,s_i$ defined there, fit a quadratic from the last incoming projections by setting
\be
 z_m=P_m,\qquad z_i-z_{i-1}=2\bigl(g_m-(m-i)\delta_m\bigr)
 \quad(1\leq i\leq m).
\ee
Define $e_i=P_i-z_i$. The backward recurrence gives
\bel{eq:elephant-defect}
 \sum_{i=0}^m|e_i|\leq
 \sum_{i=0}^m\bigl|(P_i-P_m)-2(h_i-h_m)\bigr|+
 2\sum_{j=1}^m j|\varepsilon_j|
 +2\sum_{j=1}^{m-1}j^2|r_j|
 +2\sum_{j=1}^{m-1}j^3|s_j|.
\ee
Indeed, $g_i-g_m+(m-i)\delta_m$ equals
$-\sum_{j=i}^{m-1}r_j+\sum_{j=i}^{m-1}(j-i+1)s_j$.
In summing the errors in the increments backwards from $m$, the error of increment $i$ enters exactly $i$ preceding values. Summing $i$ and $i(j-i+1)$ for $1\leq i\leq j$ gives the indicated bounds.

For the individual factors we may now replace the sum of absolute errors in~\eqref{eq:elephant-defect} by their total variation. In fact, for the fit above, with $B$ as in~\eqref{eq:exit-product-variation} and $Q_i=P_i-2h_i$, we have
\bel{eq:exit-variation-fit}
 B\leq \sum_{i=1}^m|Q_i-Q_{i-1}|+
 2\sum_{i=1}^m|h_i-h_{i-1}-g_m+(m-i)\delta_m|.
\ee
This follows by subtracting consecutive values. In particular a change of the corrected product is charged only once, regardless of the number of earlier cuts. With $p=\min_i|P_i|>0$ the proof of~\autoref{prop:individual-alternating-exits} gives, without a smallness requirement on $B/p$, for every prefix ending at $l\leq m$,
\bel{eq:elephant-stable-signed}
 \Bigl|\log\Bigl|\frac{S_lT_0}{T_lS_0}\Bigr|\Bigr|
 \leq C\max_{1\leq i\leq m}\Bigl|\log\Bigl|\frac{P_i}{P_{i-1}}\Bigr|\Bigr|
 +C B/p+2\sum_{i=1}^m\Bigl|\log\Bigl|\frac{D_i^+}{D_i^-}\Bigr|\Bigr|.
\ee
Here $D_i^\pm$ denote the two values of the protected factor, including the intervening flight. The accumulation over distinct alternations and the passages at wall $3$ still require control.

\paragraph{Comparison separately on each radial interval.}
For a stopped evolution, a single approximating geodesic over the entire history may be difficult to construct. We give an alternative in which the comparison can be restarted. The probability law of the initial data must remain the same. In the following statement the mass of a set of surviving data is measured before conditioning on survival.

\begin{proposition}[A sufficient comparison on successive intervals]\label{prop:elephant-restart}
Fix $1/2<a<1$, $0<\zeta<2a-1$ and put $p_k=(\log L+k)^{-1-\zeta}$. Consider the stopped observations of $S,T$ up to and including the first loss of a prescribed margin, with initial moduli bounded above and away from zero. Suppose the following properties hold on each reached interval $k$, including any incomplete last interval.
\begin{itemize}
\item The initial data reaching the interval map measurably to a lifted state as in Proposition~\ref{prop:elephant-solid-factors}. The image of their restricted measure is bounded by a fixed multiple of the invariant probability there, uniformly in $k,L$.
\item The observations, starting with the entrance value, match an initial string of the successive stationary products $Z_i$ in that unit interval, with the same wall labels. One has $P_i=A_k Z_i+e_i$ with $c\leq A_k\leq C$ constant on the interval and $\sum_i|e_i|\leq p_k d_k$, where $0\leq d_k\leq c/2$ and $\sum_k d_k\leq C$. A free flight may be included in the adjacent step.
\item The total absolute logarithmic changes of the protected factors, the changes of the log ratio at wall $3$ and any changes of the log ratio between consecutive lists have bounded sum. All products at the observations, including both sides of any intervening gap, are covered by the comparison.
\end{itemize}
Then with probability $1-o(1)$ one has $|ST|\geq c p_k/2$ at every reached observation for all $k\geq0$. For $K=o(L\log L)$ one also has~\eqref{eq:elephant-signed} at all reached observations with $k<K$, with probability $1-o(1)$.
\end{proposition}

The comparison of the products alone in the first two hypotheses already gives the infinite sequence of product bounds. For that conclusion alone even a subset of the stationary values suffices. For the ratio the order and wall labels matter. Matching a prefix can be replaced by matching a consecutive segment at the cost of a factor two in $J_k$. The initial density in Lemma~\ref{lem:elephant-lift} gives no such domination at later entrances by itself. A bound on the transported density at those entrances and an estimate for the errors relative to $p_k$ remain necessary for this application. The last observation in a stopped list must be included to use the result in a first failure argument.

\begin{proof}
The sublevel estimate of Step~2 of Proposition~\ref{prop:elephant-signed} applies separately to each restricted measure. Summing excludes a mass $o(1)$ over the infinite sequence. On the complement $|Z_i|\geq p_k$, so $|P_i|\geq cp_k/2$ and the sum of absolute errors in the logarithms relative to $A_kZ_i$ is at most $2d_k/c$. The constant $A_k$ cancels within each increment. By~\eqref{eq:elephant-ratio-identity} the absolute change of the log ratio up to any observation in this interval is bounded by $J_k$ plus summable errors, where $J_k$ is the maximum absolute signed sum for the comparison state, set to zero on data that never reach $k$.

The $J_k$ need not be successive iterates of a single map. Nevertheless~\eqref{eq:elephant-signed-mean} gives $\mathbb E J_k\leq C/L$. For any $b>0$, monotonicity of the denominator and Markov's inequality give
\be
 \mathbb P\Bigl(\exists\,j<K,\ \sum_{k=0}^j J_k>b\log(\log L+j)\Bigr)
 \leq\frac{C}{bL}\sum_{k=0}^{K-1}\frac{1}{\log(\log L+k)}=o(1).
\ee
Indeed, divide each term of the partial sum by its own denominator and extend the resulting nonnegative sum to $K-1$. The first $\lceil L\rceil$ terms cost $O(1/\log\log L)$ after division by $L$, and the rest cost $O(K/(L\log L))$. Choosing $b<2a-1-\zeta$ completes the proof as in Step~3 of Proposition~\ref{prop:elephant-signed}.
\end{proof}

\paragraph{A comparison criterion using the entire sequence.}
The last argument also gives a way to transfer the probability bound without differentiating a small product at a moving time. We specify the error needed for this alternative. Suppose each stopped history can be associated measurably with a lifted ray and $w$ with joint law dominated by a fixed multiple of the invariant law above. It suffices to do this separately for each finite horizon with the same constants and the same original data law. Suppose its selected products, in order, satisfy~\eqref{eq:elephant-stationary} with the stationary values read along the associated ray, $A$ fixed along the history and bounded above and below, and errors at most $C\rho^{-\gamma}$ for some $\gamma>0$. Require a uniformly bounded initial $|\log|S/T||$ and $\rho\asymp Le^k$ at observations matched to interval $k$, and allow omissions of intermediate stationary values in the ordered list. The total variation on a subsequence cannot exceed that on the full list. Allow repetitions and require at most $C\rho^\xi$ observations per unit interval, with $\xi<\gamma$. Suppose also that the absolute logarithmic changes of the protected factors in~\eqref{eq:elephant-ratio-identity} and the changes of the ratio at wall $3$ have bounded sum, including errors between the observations.

Given $\epsilon>0$, take $0<\nu<\min(1/3,\gamma-\xi,2\epsilon)$ and $0<\lambda<2\epsilon-\nu$ as in Steps~{\bf 3} and~{\bf 4} of~\autoref{prop:elephant-solid-factors}. Then the total cost of replacing the logarithms on each interval is bounded by $C(Le^k)^{\xi+\nu-\gamma}$, by the lower bound on $m_Z$ in the proof. Thus the simultaneous power bound~\eqref{eq:elephant-solid-factors} holds at the matched observations, by the triangle inequality for the logarithmic changes and the uniform exceptional estimate. For increasing finite horizons, continuity of probability for increasing first-loss events gives the infinite-horizon bound. One still needs to check the margins between observations. This criterion does not assume a signed estimate for the logarithmic changes of the ratio. Its new requirements are the joint domination of the lifted variables and an ordered comparison of the products with decaying error, neither of which follows from angular concentration alone.

With $\rho^2\asymp 2+t$, a stop rate $\hstop=\delta_{\rm s}\log(2+t)$ would allow this power estimate for $0<\epsilon<2\delta_{\rm s}$. For the square-root ridge function and $\hcomp(t)=c_{\rm comp}(2+t)^{1/3}$ in~\eqref{eq:rates-ridge}, the basic condition~\eqref{eq:triple-bracket-decay} then requires $\delta_{\rm s}<1/6$. The logarithmic bound on $e^{\hstop}$ in~\eqref{eq:long-time-rate-bounds} fails for every such positive $\delta_{\rm s}$. In particular the power estimate cannot be substituted in the current hypotheses in dimension $3$ of Proposition~\ref{prop:wall-variation-before-stop} or in the continuation proof without rechecking the losses there. Theorem~\ref{thm:elephant-fluct} below shows why a logarithmic target cannot hold indefinitely in the frozen model under this law.

\begin{remark}[Remaining estimates for the coefficients]\label{rem:elephant-factor-gap}
For unrestricted histories of the projected Einstein evolution, a comparison based on the frozen model would require a direct estimate of the mass of first losses of $S,T$ or two further bounds, namely the uniform slice estimates~\eqref{eq:elephant-slice-input} for the pertinent observations, with constants compatible with the choice of initial scale and threshold, and the signed bound or its probabilistic substitute in~\eqref{eq:elephant-ratio-target}. The moving-time derivative~\eqref{eq:elephant-moving-entrance} and the effect of changes of itinerary are part of the first requirement. The ideal comparison in Proposition~\ref{prop:elephant-model-slice} provides a slope of order $L^{-1}$, not one of order one in its parameter, and the initial projected family need not have exactly the ideal itinerary.

The derivative estimates in~\eqref{eq:three-ratio-derivative}--\eqref{eq:three-ratio-sum}, the cross-wall term~\eqref{eq:three-cross-error}, and the higher-order requirements of Section~\ref{sec:three-returns}, presently expressed for example in~\eqref{eq:three-terminal-test}, belong to the deterministic continuation argument. They should be checked in the final proof of Part~II or replaced by its improved bounds, rather than imposed as additional independent probabilistic conclusions without proof. A change of $H_{\rm stop}$ can alter both the sufficient product threshold and the estimates in the deterministic proof. We do not choose that rate solely to make the probability bound summable.
\end{remark}

\subsection{Fluctuations across successive excursions in the solid billiard}
\label{subsec:elephant-fluct}

\paragraph{The distinction between two limits.}
The bound in Proposition~\ref{prop:elephant-signed} allows the length to grow with $L$. We now fix $L$ and follow the same ray indefinitely. The signed changes between excursions have a nontrivial fluctuation even though their mean vanishes. We give the argument in detail since this affects the choice of a stopping condition in dimension $3$.

\begin{theorem}[Failure of a logarithmic lower bound in the frozen model]\label{thm:elephant-fluct}
Fix sufficiently large $L$ in the solid model of Proposition~\ref{prop:elephant-solid-factors}, with the same absolutely continuous prepared parameter law. At the observations of that model, for almost every ray with its accompanying parameters and every $b>0$, one has
\bel{eq:elephant-failure}
 \liminf_{\rho\to\infty} (1+\log\rho)^b\min(|S|,|T|)=0.
\ee
More precisely, one can replace $(1+\log\rho)^b$ in~\eqref{eq:elephant-failure} by $\exp(b\sqrt{1+\log(\rho/\rho_0)})$. The same conclusion holds for the stationary products $A Z_i$ under the invariant lifted law with $A$ fixed and positive. Here the factor updates are exact. The statement concerns the simultaneous test of the two factors at all observations.
\end{theorem}

We first describe the return coordinates, then prove a probability estimate for the return sums. The last part of the proof identifies a periodic obstruction to zero variance. We do not infer a statement about a set of positive measure from a periodic orbit alone.

\paragraph{Return coordinates and the normal.}
Use the upper half-plane of~\eqref{eq:triangle-upper-half}. In an unfolded copy take the ordered backward and forward endpoints to be $-y,r=1/x$, with $0<x,y<1$. Start just after the crossing of the imaginary axis towards the right. With $a=\lfloor 1/x\rfloor$, the next section is the crossing of the vertical line at $a$. The change $z\mapsto1/(\bar z-a)$ takes that crossing to the initial section and acts by
\bel{eq:elephant-gauss}
 B(x,y)=\bigl(1/x-a,1/(a+y)\bigr),\qquad
 d\mu=\frac{dx\,dy}{\log 2\,(1+xy)^2}.
\ee
The inverse digit is $\lfloor1/y'\rfloor$ at the image. Direct substitution proves invariance and normalization. Horizontal translations and the inversion here are the products of reflections in~\eqref{eq:triangle-upper-half}. The crossings have heights $\sqrt{ry}$ and $\sqrt{(r-a)(a+y)}$. The length between them is
$\frac12\log(r(a+y)/(y(r-a)))$, by integrating along the semicircle. Its mean is finite by invariance and integrability of $|\log x|,|\log y|$. Infinite consecutive crossings escape to infinite length, since the product of successive $1/x$ over two digits is at least two and the length is at least $\frac12\log r$.

These coordinates suffice for almost every initial state. Translate the forward endpoint into $(0,1)$ and apply inversion, then use its continued fraction digits. The backward endpoint eventually belongs to $(-1,0)$. Indeed while above one it must either follow the same digits or, at the first discrepancy, become negative or lie in $(0,1)$ after the next inversion about an integer. In the latter case one more step makes it negative. A negative endpoint enters $(-1,0)$ in one step. The common infinite digit string would force equal endpoints by contraction of the inverse branches. We discard rational endpoints. The first section may be behind the initial point, which only changes a finite beginning. The endpoint law is absolutely continuous since the two endpoints and distance along a geodesic are smooth local coordinates for unit tangent vectors. The reduction uses countably many fractional linear maps with nonzero derivatives. This also proves absolute continuity jointly with $w$ for the prepared law by the domination in Proposition~\ref{prop:elephant-solid-factors}.

Write $h(N)=G(-V,N)$. A choice of the normal in the reduced coordinates is
\be
 N=\frac{\sigma}{\sqrt2(r+y)}
 (r-y,2-r+y,-2ry-r+y),\qquad \sigma\in\{1,-1\}.
\ee
Indeed this unit vector is perpendicular to both null endpoints $(u,1-u,u^2-u)$ for $u=-y,r$. The change of chart is $R_3(R_1R_2)^a$ with the rightmost reflection applied first. To check the sign, the sum of the first two components is unchanged by $R_1R_2$. After the translation the two endpoints are $-(y+a),r-a$. In these coordinates the sum of the first and third components is $-(y+a)(r-a)$ times the sum of the first two. Thus $R_3$ reverses the sign of that last sum and changes $\sigma$ to $-\sigma$. At either section the point just to the right of the imaginary axis folds by the identity or $R_3$, according as its height is above or below one. This last reflection leaves $h$ unchanged and has zero ratio increment. Hence the signed change for this return can be evaluated by the list of $a$ pairs $2,1$ followed by $3$, using $\log|w+2h(N)/L|$ at each state. Indeed the signed sum is unchanged under the relations described in Section~\ref{subsec:ratio-across}. Equivalently, two gallery paths with these endpoints in the tiling differ by backtracking and circuits about finite vertices, by deforming one path to the other in the upper half-plane. The circuits have zero sum by the commuting and braid relations. For each fixed itinerary the additional intermediate expressions used by these relations are affine in $w$ with slope one. Excluding their zeros for all finite reflection sequences costs zero mass by countability. The identity therefore applies to the actual logarithm even when successive products have opposite signs.

The digit list need not coincide term by term with the physical contacts. Only its total signed change is used for the return. Group two returns to keep the sign fixed. Put $U=B^2$ and let $f=f_w(x,y)$ be the resulting signed change, for either fixed initial sign. Write $f_j=f\circ U^j$. The marginal of $x$ is $d\pi=dx/((1+x)\log 2)$. In the estimates below norms in $w$ use normalized Lebesgue measure on the compact interval of Proposition~\ref{prop:elephant-solid-factors}.

\paragraph{Dependence on the digits.}
Let $\mathcal E$ denote conditional expectation given $x$ at fixed $w$. We use the following two estimates, with constants allowed to depend on $L$ and with $0<\theta<1$.
\bel{eq:elephant-project}
 \|f_j-\mathcal E f_j\|_2+
 \|\mathcal E(f_{-j}-\textstyle\int f\,d\mu)\|_2
 \leq C\theta^j,\qquad j\geq1.
\ee
Here the norm includes $(x,y,w)$ and the mean is taken separately for each $w$.

\begin{proof}
\noindent{\bf 1.} \emph{The size and continuity of a return.}
For a digit $a$, the arguments are $w+c_i$ for $0\leq i\leq2a$, where $c_i=2h(N_i)/L$. These shifts and their first derivatives in $(x,y)$ on the digit rectangle are bounded by $C(1+a)^d$ for fixed $d$. Indeed $R_1R_2$ is unipotent with cube of its difference from the identity zero, and $1/x\leq a+1$. The shifts form a quadratic sequence by the alternating recurrence. Lemma~\ref{lem:elephant-alternating} bounds the absolute return sum by a constant times $\max_i|\log|w+c_i||$. The positive part is $O(1+\log(1+a))$ and the negative tail in $w$ is bounded by $\min(1,C(1+a)e^{-u})$ at level $u$. Thus the $L^2(dw)$ norm is at most $C(1+\log(1+a))$, uniformly on the rectangle. Also
\be
 \|\log|w+c|-\log|w+c'|\|_{L^2(dw)}
 \leq C|c-c'|^{1/2}.
\ee
Indeed after translation and rescaling the squared norm is bounded by a constant times $|c-c'|$ times the integral of $\log^2|z/(z+1)|$ on the real line, finite at both singularities and at infinity. Summation gives a bound for the difference of two return sums by $C(1+a)^{d'}$ times the square root of the distance in the rectangle, in the same norm. For a pair of digits the bounds hold with $a$ replaced by their maximum, by the chain rule.

\vskip.2cm
\noindent{\bf 2.} \emph{Past and future.}
The inverse branches $u\mapsto1/(a+u)$ contract by at least a factor $1/4$ every two steps, by differentiating a composition. At fixed $x$, two choices of $y$ therefore give points at distance at most $4^{-j}$ after $j$ pairs. Use Step~1 for the next pair when both digits are at most $e^{\delta j}$, with $\delta>0$ small. The remaining squared norm is exponentially small since each digit has probability at most $C/a^2$ at value $a$ and the squared size grows at most logarithmically squared in the larger digit. Averaging over the second choice of $y$ proves the first bound of~\eqref{eq:elephant-project}.

For the other direction the transfer operator of the digit map on the marginal is
\be
 \mathcal P g(x)=\sum_{a\geq1}
 \frac{1+x}{(a+x)(a+1+x)}g\bigl(1/(a+x)\bigr).
\ee
This follows by change of variables, so $\mathcal E f_{-j}=\mathcal P^{2j}\mathcal E f$. For Lipschitz functions with values in $L^2(dw)$ the Lipschitz seminorm contracts by a factor at most
$3/4+\sum_{a\geq1}(a+1)^{-3}<1$.
Indeed moving the arguments costs at most $1/2+1/4$, since the first weight is at most $1/2$. For the weights sum by parts, using the cumulative weight $a/(a+1+x)$ and adjacent argument distance $1/((a+x)(a+1+x))$. The product of this distance with the absolute derivative of the cumulative weight is at most $(a+1)^{-3}$. The strict inequality follows by bounding the tail after the first term by the integral of $t^{-3}$ from two to infinity. In particular iterates converge uniformly to the mean for Lipschitz functions.

\vskip.2cm
\noindent{\bf 3.} \emph{Removing the discontinuities.}
Approximate $\mathcal E f$ by its means on cylinders of $j$ digits, for $j\geq2$. The $L^2$ error is exponentially small. Indeed their diameters are at most $4^{-\lfloor j/2\rfloor}$ and the conditional density $(1+x)/(1+xy)^2$ of $y$ has uniformly bounded derivative in $x$. Apply Step~1 and the digit truncation of Step~2 to the first two digits. After $j$ applications of $\mathcal P$ the cylinder approximation has uniformly bounded Lipschitz seminorm. In fact each inverse branch $\psi$ of length $j$ has weight $(1+x)|\psi'(x)|/(1+\psi(x))$ with logarithmic derivative bounded by four, since the denominator of $\psi$ is $q+q'x$ with $0\leq q'\leq q$. Its weight and derivative are thus bounded by a constant times the marginal mass of the cylinder. Sum against the norms of the cylinder means and use Cauchy--Schwarz. The next $j$ iterations contract the seminorm exponentially. The $L^2$ contraction of $\mathcal P$ controls the original approximation error and proves~\eqref{eq:elephant-project}.
\end{proof}

\paragraph{Reversal and the mean.}
Let $J$ interchange $x,y$. Reversing one segment and reflecting the horizontal coordinate about $a/2$ gives $JB(x,y)$ with the same initial sign, since horizontal reflection and translation preserve $N^1+N^2$. For the signed sum it is convenient to count half the crossing of wall $1$ at each endpoint. In fact, if $d(N)=\log|Z(N)/Z(R_1N)|$, where $Z(N)=w+2h(N)/L$, this changes a return sum by $(d(N_{\rm start})-d(N_{\rm end}))/2$. A possible folding by $R_3$ has no effect, since it commutes with $R_1$ and preserves $Z$. With half crossings the reversed sum is exactly the negative of the forward sum. Indeed the reversed initial normal is transformed by $z\mapsto a-\bar z$, so its $h$ is that of $R_1N_{\rm end}$, as $R_3$ leaves $h$ unchanged. Thus the halves on the two sides of the section are interchanged. Write $F_\sigma$ for one full return and $d_\sigma(x,y)=d(N(x,y,\sigma))$. In the reversed list the initial crossing is the last one of the forward list. In particular $d_\sigma\circ JB=-d_{-\sigma}\circ B$ and $F_\sigma+F_\sigma\circ JB=d_{-\sigma}\circ B-d_\sigma$. The map $JB$ preserves $\mu$, and the endpoint corrections telescope over two returns. All terms are integrable for almost every $w$ by the logarithm estimate above and the bounded initial normal in reduced coordinates. Thus the following function is antisymmetric under $JB$.
\be
 F_\sigma+\tfrac12(d_\sigma-d_{-\sigma}\circ B).
\ee
Its integral is zero at each sign separately. Adding the two resulting identities gives $\int f_w\,d\mu=0$ for almost every $w$.

\paragraph{A decomposition of the signed sum.}
In this paragraph fix $w$ outside a null set. The sums of the two norms in~\eqref{eq:elephant-project}, now taken in $L^2(\mu)$ only, are finite for almost every $w$ by integration. Define
\bel{eq:elephant-mart}
 H=\sum_{j\geq0}(f_j-\mathcal E f_j)-\sum_{j\geq1}\mathcal E f_{-j},
 \qquad D=f-H+H\circ U .
\ee
Both series also converge in the joint $L^2$ space. Let $\mathcal F_i$ be the information in the forward coordinate at pair $i$, so $\mathcal F_{i+1}\subset\mathcal F_i$, and denote conditional expectation onto it by $\mathcal E_i$. In particular $\mathcal E_0=\mathcal E$. Cancelling the unprojected terms in finite partial sums shows that $D$ is $\mathcal F_0$-measurable, since the last difference $f_{j+1}-(\mathcal E f_j)\circ U$ tends to zero in $L^2$. Also
\be
 \mathcal E_1(f-H)=\sum_{i\leq0}\mathcal E_1 f_i
 =-(\mathcal E H)\circ U .
\ee
Thus $\mathcal E_1 D=0$. In particular the $D\circ U^j$ are pairwise orthogonal. Their squared norm $v(w)=\int D^2\,d\mu$ is the limiting variance per pair, since the remaining term in the sum is $H-H\circ U^n$.

\paragraph{Nonvanishing of the variance.}
We prove $v(w)>0$ for almost every $w$ for both initial signs. Suppose it vanishes on a measurable set $E$ of positive measure for one sign. In $L^2(E,dw)$ the return function is then $H-H\circ U$. We show that its sum along the repeated digit string $(1,1,2,3)$ must vanish.

Let $C_n$ prescribe the first $4n$ digits as $n$ copies of this string, leaving the past free. The normalized integral over $C_n$ of the $L^2(E)$ norm of $H$ is bounded independently of $n$. Here are the details for the two series in~\eqref{eq:elephant-mart}.
\begin{itemize}
\item For $0\leq j<2n$ the forward differences are bounded in $L^2(E)$ by $C2^{-j}$ at every point of the cylinder, by contraction in $y$ and the bounded pair of digits. For $j\geq2n$ the marginal of the forward coordinate after $2n$ pairs has density at most $C$ relative to $\pi$ by the inverse branch weight bound in Step~3 above. This bound persists under further iteration. The truncation in Step~2 therefore still gives an exponentially small mean norm, regardless of the conditional past. Here we use the pointwise bound on the oscillation over the past at a prescribed forward coordinate, avoiding division by the mass of the cylinder.
\item The past series has uniformly summable $L^2(E)$ norms at every forward coordinate up to null sets. Indeed in Step~3 the cylinder approximation error after the first $j$ iterations is uniformly exponentially small as well. On each cylinder use the supremum of the $L^2(dw)$ oscillation of $\mathcal E f$. It is exponentially small for the truncated first pair, and at most $C(1+\log(1+\max(a_1,a_2)))$ otherwise, where $a_1,a_2$ are the first two digits. The inverse branch weights are bounded by $C$ times the cylinder masses, so the sum of these errors is exponentially small uniformly in $x$. The Lipschitz part is already uniform.
\end{itemize}
The same bounded mean norm holds for $H\circ U^{2n}$ on $C_n$, by the second estimate and the forward marginal bound just proved, using the contraction in $y$ from that point on. Thus the mean norm of $\sum_{j=0}^{2n-1}f_j$ on $C_n$ is bounded. On the other hand, its difference from $n$ times the periodic sum has uniformly bounded $L^2(E)$ norm pointwise on $C_n$. At pair $j$ the two past coordinates differ by at most $4^{-j}$ and the future coordinates by at most $4^{-(2n-j)}$. Apply the square root continuity estimate and sum the two geometric series. Dividing by $n$ proves the claimed vanishing.

For this periodic string the continued fraction matrix is the product of the four matrices $\bigl(\begin{smallmatrix}a&1\\1&0\end{smallmatrix}\bigr)$. Its entries in reading order are $17,5,10,3$. Thus the endpoints solve $10u^2-14u-5=0$, and the initial normal is $\sigma(14,6,-24)/\sqrt{792}$. For clarity we give the full calculation of the periodic change. Omitting the reflections at wall $3$ only from the list of values, since they preserve $h$, we obtain the following successive values of $\sigma\sqrt{792}\,h$
\be
 (c_0,\ldots,c_{14})=(6,-2,10,4,-20,-30,-26,-8,24,46,58,60,52,34,6).
\ee
Indeed each pair first interchanges the first two components, then maps $(u,v,z)$ to $(-u,v+2u,z+2u)$. After each digit interchange the last two components. This returns the initial vector after four digits. The periodic sum is
\bel{eq:elephant-cycle}
 \sum_{i=1}^{14}(-1)^i
 \log\Bigl|\frac{w+2\sigma c_i/(L\sqrt{792})}
                   {w+2\sigma c_{i-1}/(L\sqrt{792})}\Bigr|.
\ee
One can check nonconstancy directly. In the rational product before taking the absolute logarithm the exponent of the factor corresponding to $c_1=-2$ is $-2$, and no other entry equals $-2$. In particular the product has a genuine pole. The sums of $(-1)^i(c_i^p-c_{i-1}^p)$ vanish for $1\leq p\leq4$ and equal $49766400$ for $p=5$. The expansion at infinity of the signed logarithm therefore has a nonzero fifth coefficient. Equivalently the rational function inside the combined logarithm is nonconstant, so its modulus can equal one at only finitely many real $w$. This contradicts vanishing on $E$. The calculation uses the reflection identity on the digit string even if a particular geometric representative meets a vertex.

\paragraph{Dispersion of the sums.}
For completeness we justify the probability limit used below. At fixed $w$ with $v=v(w)>0$ we have
\bel{eq:elephant-clt}
 \frac1{\sqrt n}\sum_{j=0}^{n-1} f_j
 \ \longrightarrow\ \mathcal N(0,v)
 \qquad\text{in distribution under }\mu .
\ee
First the averages of $D^2\circ U^j$ converge to $v$ in $L^1$. Indeed $D$ depends only on the forward coordinate. For a bounded Lipschitz function of that coordinate, the transfer contraction in Step~2 gives summable centered correlations, hence convergence of the averages in $L^2$ by expanding the square. Approximation in $L^1(\pi)$ gives the result for $D^2$.

Write $D_j=D\circ U^j$, $Z_j=\exp(it\sum_{l=j}^{n-1}D_l/\sqrt n)$ and $Z_n=1$, for a fixed real $t$. Here $Z_j$ is local to this calculation. With $q=\exp(-t^2v/(2n))$, telescoping $\mathbb E Z_0-q^n$ and expanding the exponential gives
\be
 \mathbb E Z_0-q^n=
 -\frac{t^2}{2n}\sum_{j=0}^{n-1}q^j\mathbb E\bigl[Z_{j+1}(D_j^2-v)\bigr]+o(1).
\ee
The linear term vanishes by conditioning on $\mathcal F_{j+1}$. The summed remainders tend to zero by dominated convergence with majorant $C_tD^2$ after rescaling. Divide the sum into blocks of fixed length $m$. Replacing $q^j Z_{j+1}$ by its value at the last index of the block costs $o(1)$ after division by $n$. Indeed the $L^1$ difference of the weights is $O_t(m/n+m\|D\|_1/\sqrt n)$ for fixed $v$, and we may first truncate $D_j^2$ with uniformly small tail. The resulting absolute bound after division by $n$ is at most the $L^1$ norm of the centered average over $m$ terms, up to a vanishing incomplete block. Let $n$ and then $m$ tend to infinity. This proves convergence of characteristic functions to $\exp(-t^2v/2)$. The endpoint difference in~\eqref{eq:elephant-mart} divided by $\sqrt n$ tends to zero in $L^2$, proving~\eqref{eq:elephant-clt} by the continuity theorem for characteristic functions.

\begin{proof}[Proof of Theorem~\ref{thm:elephant-fluct}]
The paired transformation $U$ is ergodic. Indeed the transfer contraction and approximation by Lipschitz functions give mixing on the forward coordinate, first for Lipschitz test functions and then for bounded measurable functions by $L^2$ approximation. Functions of finitely many past and future digits can be shifted together by a fixed number of pairs to become functions of the forward coordinate. They are dense in $L^2(\mu)$ since both coordinates are determined by their digits. This proves mixing, hence ergodicity, on the square.

At almost every fixed $w$, for each integer $M>0$ the probability of $\tau\sum_{j=0}^{n-1}f_j>M\sqrt n$ for either $\tau=1$ or $\tau=-1$ tends to a strictly positive number by~\eqref{eq:elephant-clt}. The probability of infinitely many such events is at least this limit, by taking decreasing unions of tails. The event that the limit superior of the corresponding normalized signed values is at least $M$ is invariant, since shifting the starting point removes a fixed first term and replaces $n$ by $n+1$. It therefore has full measure. Taking all integers $M$ gives
\bel{eq:elephant-limsup}
 \limsup_{n\to\infty}
 \frac{\tau\sum_{j=0}^{n-1}f_j}{\sqrt n}=\infty\quad(\tau=\pm1)
 \qquad\text{almost surely}.
\ee
This conclusion passes by integration in $w$ and absolute continuity to the reduced endpoints of the prepared law. At the section the normal is uniformly bounded, hence the stationary product is bounded above in modulus. The distance through $n$ pairs is at most a finite random constant times $n$ almost surely. Indeed the maximal inequality of Step~3 of Proposition~\ref{prop:elephant-solid-factors} applied to the integrable pair length bounds the probability that any average exceeds $M$ by its mean divided by $M$. The same linear bound holds with one additional pair. The arbitrary finite initial segment changes the log ratio by a fixed additive constant.

It remains to restore the longitudinal term in~\eqref{eq:elephant-stationary} at fixed $L$. Step~4 of Proposition~\ref{prop:elephant-solid-factors} bounds the sum over all unit intervals of the probabilities of its exceptional events, also for fixed $L$. Almost surely only finitely many occur. On the remaining tail the logarithmic errors are absolutely summable by that step. All earlier products are nonzero almost surely by~\eqref{eq:elephant-kappa}. The changes of the true and stationary log ratios thus differ by a bounded amount. The section observations are just after wall $1$, so they belong to the sequence of selected values. Writing $R=\log|S/T|$, we obtain $\limsup |R|/\sqrt{1+\log(\rho/\rho_0)}=\infty$ at the section crossings. Along a subsequence with $|R|/\sqrt{1+\log(\rho/\rho_0)}\to\infty$ we obtain for every fixed $b>0$
\be
 e^{2b\sqrt{1+\log(\rho/\rho_0)}}\min(|S|,|T|)^2
 =|ST|\exp\bigl(2b\sqrt{1+\log(\rho/\rho_0)}-|R|\bigr)\longrightarrow0.\qedhere
\ee
\end{proof}

\begin{corollary}[Testing only the coefficient of the wall encountered]\label{cor:elephant-active}
Under the hypotheses of Theorem~\ref{thm:elephant-fluct}, restrict the observations to contacts at walls $1,2$ and let $A$ denote the wall encountered. Then for almost every prepared trajectory and every $b>0$ one has
\be
 \liminf_{\rho\to\infty}(1+\log\rho)^b|C_A|=0 .
\ee
\end{corollary}

\begin{proof}
At the reduced section the imaginary axis is wall $1$ even below height one, since inversion in wall $3$ preserves the axis. If $T$ is the smaller factor, the active coefficient is already $T/2$. Otherwise follow the ray to the next contact at wall $2$. There must be such a contact before the next section. Indeed two contacts at wall $1$ separated only by reflections at wall $3$ would unfold to two crossings of the same geodesic, since $R_3$ preserves wall $1$. The two successive section crossings are distinct. Up to the first intervening contact at wall $2$, $S$ is unchanged, and there the active coefficient is $S/2$. The radius at that contact is at most that of the next section. The linear bound on the length in the proof of Theorem~\ref{thm:elephant-fluct} holds also with one extra pair, so the same subsequence argument applies even with the multiplier $\exp(b\sqrt{1+\log(\rho/\rho_0)})$.
\end{proof}

\paragraph{An almost sure upper bound between all returns.}
Thus no fixed multiple of the square root of the radial length bounds the absolute log ratio for all times. The same proof gives a positive estimate at a slower rate. For fixed $L$ and every $\delta>0$, almost surely there exists a finite trajectory-dependent constant $C$ such that at every observation, with $s_{\rm r}=\log(\rho/\rho_0)$,
\bel{eq:elephant-asrate}
 |\log|S/T||\leq C\sqrt{1+s_{\rm r}}\,\bigl(\log(2+s_{\rm r})\bigr)^{1/2+\delta}.
\ee
Indeed, for $m$ pairs sum the differences $D_j$ backwards, starting with $D_{m-1}$. These partial sums form a martingale. The probability that their maximum modulus exceeds $u$ is at most $m v(w)/u^2$, by stopping at the first crossing and using conditional Jensen for the square of the terminal value. Forward sums are differences of two backward sums. The maximum of $|H|\circ U^j$ for $0\leq j\leq m$ has the analogous tail by the union bound. We also need the changes inside a pair.

For a pair of length $\tau$ let $J^*$ be the largest absolute partial signed change along the actual pair. Then $(J^*)^2$ is integrable under $\mu\,dw$ for either sign. To see this, the segment with endpoints $-y,r$ is a semicircle of squared height $(u+y)(r-u)$ at horizontal coordinate $u$. If $a\geq2$, on $1\leq u\leq a-1$ its height is at least one. On $0\leq u\leq1$ one has $(u+y)(r-u)\geq u(1-u)$, so the segment stays above the semicircle of diameter $[0,1]$. Likewise on $[a-1,a]$ it stays above the semicircle of diameter $[a-1,a]$. Thus on each unit strip $[j,j+1]$ it stays inside the ideal triangle with vertices $j,j+1,\infty$. Each such triangle consists of six copies of the chamber. Indeed after translation to $[0,1]$, bisect at $1/2$. On the first half, fold across the unit circle when below it. The resulting real coordinate lies between zero and one since $|z|^2\geq\Re z$. If it exceeds $1/2$, reflect across that vertical, which leaves the point outside the unit circle by $|1-z|^2\geq |z|^2$ before inversion. The second half follows by symmetry. Thus the two outer strips contribute only boundedly many contacts, with folding maps given by a translation by at most $a$ followed by maps from a fixed finite set. The central strips have only alternating vertical contacts. The same description covers $a=1,2$ with no central strip. All shifts of the logarithm are polynomially bounded in $1+a$, since translations act by the unipotent matrices used above. Lemma~\ref{lem:elephant-alternating} on the central portion and the bounded number of other terms now give the same second moment bound as for the formal list.

Finally take $m=2^l$ and $u=2^{l/2}(1+l)^{1/2+\delta}$. The three maximal probabilities for $D,H,J^*$ are summable in $l$ after integration in $w$. The almost sure conclusion transfers to the initial law by absolute continuity. A pair has length at least $\frac12\log 2$, so the number of completed pairs is at most linear in the elapsed length up to an initial shift. The summable longitudinal errors preserve~\eqref{eq:elephant-asrate}. By the all-time sublevel estimate of Proposition~\ref{prop:elephant-whole} and summation, $|ST|\geq(1+k)^{-2}$ eventually almost surely on unit interval $k$. Consequently both moduli are bounded below by the exponential of the negative right-hand side of~\eqref{eq:elephant-asrate}, after enlargement of the random constant. The random constant here depends on $L$. We next give a uniform estimate in probability.

\paragraph{Uniformity in the initial scale.}
The almost sure estimate at fixed $L$ can be strengthened for the prepared law. There is no need to compare two different evolutions of the same initial datum. We use a common dominating measure for the initial position, direction, normal sign and $w$.

\begin{proposition}[A simultaneous bound from the first observation in the solid model]\label{prop:elephant-uniform}
Under the law of Proposition~\ref{prop:elephant-solid-factors} assume the initial moduli are bounded above and separated from zero uniformly, as in the construction. For $1/2<\chi<1$ and any fixed $c>0$, with probability tending to one as $L\to\infty$, at every observation one has
\bel{eq:elephant-uniform}
 e^{-c(\log L+s_{\rm r})^\chi}\leq
 \min(|S|,|T|)\leq\max(|S|,|T|)\leq e^{c(\log L+s_{\rm r})^\chi}.
\ee
The probability bound is uniform in the choice of a single center in the prescribed ball.
\end{proposition}

\begin{proof}
\noindent{\bf 1.} \emph{Uniform estimates on the section.}
The constants in~\eqref{eq:elephant-project} may be chosen independently of $L\geq1$ in the joint norm. Indeed all shifts and their derivatives have the factor $1/L$, and the translation estimate for the logarithm is uniform even at a zero. The compact interval for $w$ stays fixed. The same proof for actual contacts in the two outer strips and the central strips gives a uniform joint second moment for $J^*$. Hence
\be
 \int (H^2+D^2+(J^*)^2)\,d\mu\,dw\leq C
\ee
for both signs. The maximal estimates used for~\eqref{eq:elephant-asrate}, integrated in $w$, bound the probability of a stationary signed change larger in modulus than $u$ at any observation in the first $m$ pairs by $Cm/u^2$. No lower bound on $v(w)$ enters this argument.

Put $b=\log L$. For pairs with indices from $2^l$ to $2^{l+1}-1$, starting at index one, apply this maximal estimate with $m=2^{l+1}$ and $u=\varepsilon(b+2^l)^\chi$. The exceptional mass is bounded by
\be
 C\varepsilon^{-2}\sum_{l\geq0}\frac{2^l}{(b+2^l)^{2\chi}}
 \leq C_\chi\varepsilon^{-2}b^{1-2\chi}.
\ee
We split at $2^l=b$. Since each completed pair has length at least $\frac12\log 2$, the bound on the signed change is $C_\chi\varepsilon(b+s_{\rm r})^\chi$ when measured from the first future reduced section.

\vskip.2cm
\noindent{\bf 2.} \emph{Transfer back to the initial states.}
Push the fixed dominating probability of Proposition~\ref{prop:elephant-solid-factors} to the first future reduced section using the endpoint algorithm above, taking the first future crossing after reduction. This pushforward is independent of $L$, since neither the chart nor the choice of crossing uses $L$ or $w$. It is absolutely continuous relative to $\mu\,dw$ times counting measure on the signs. In particular any sequence of sets with reference mass tending to zero has pushforward mass tending to zero, without a bounded density at that section. Before that crossing there are almost surely finitely many contacts by local finiteness. For each such initial state all its stationary products on this finite list converge to $w>0$ after normalization by $A$, so their signed changes tend to zero uniformly on this list. Dominated convergence for the indicators of failure and domination of the prepared law suffice. This proves that the supremum of the normalized absolute stationary change tends to zero in probability, since $\varepsilon$ is arbitrary.

\vskip.2cm
\noindent{\bf 3.} \emph{Both moduli.}
Step~4 of Proposition~\ref{prop:elephant-solid-factors} restores the longitudinal term with total logarithmic error $o(1)$ outside a set of mass $o(1)$. For clarity we also need the upper tail of the product. On unit interval $k$, exclude a maximum height greater than $(b+k)^2$ and a minimum $|Z_i|$ less than $(b+k)^{-2}$. The sum of the costs is $O((1+\log b)/b)$ by the cusp tail and the integration in $w$ of Proposition~\ref{prop:elephant-whole}. Since $|Z_i|\leq C(1+(b+k)^2/L)$ there, we obtain $|\log|ST||\leq C(1+\log(b+k))$. This is uniformly negligible relative to $(b+k)^\chi$. The two individual logarithms are half the sum and half the difference of the logarithms of the product and ratio. This proves~\eqref{eq:elephant-uniform}.
\end{proof}

\paragraph{Consequences for the stopping rate.}
Suppose $\log t$ is comparable to $1+s_{\rm r}$ at late contacts, with fixed positive comparison constants along the ray. Consider the family $\hstop(t)=(\log t)^\chi$, $\chi>0$. At fixed $L$ the preceding estimates give the following distinction in the frozen model.
\begin{itemize}
\item For $\chi\leq1/2$ even the active lower bound fails infinitely often, also after multiplying $\hstop$ by any fixed positive constant, by Corollary~\ref{cor:elephant-active} and its proof.
\item For $\chi>1/2$ both factors eventually exceed $2e^{-\hstop}$ at every observation by~\eqref{eq:elephant-asrate} and the product estimate. The finite initial segment at fixed $L$ is not covered by this almost sure argument. To cover it in probability as $L$ increases, apply~\autoref{prop:elephant-uniform} with $1/2<\chi^\prime<\min(\chi,1)$ and the uniform comparison $\log t\gtrsim\log L+s_{\rm r}$ from $\rho^2\asymp 2+t$, $\rho_0\asymp L$. The comparison at late contacts for each fixed $L$ alone would not give this uniform conclusion.
\end{itemize}
For $1/2<\chi<1$ the loss $e^{\hstop}$ is smaller than every positive power of $2+t$ at late times. It exceeds every fixed power of $\log t$, so the long-time bounds~\eqref{eq:long-time-rate-bounds} must be reconsidered before adopting such a rate. This distinction identifies the loss to examine in Part~II without prescribing an admissible triple for the Einstein equations.

\paragraph{Implication for the comparison with Einstein histories.}
The same obstruction applies on any measurable set of infinite histories mapping absolutely continuously to these lifted rays if all successive wall labels and observations match, the logarithmic product errors and protected-factor errors are absolutely summable, the changes at wall $3$ are absolutely summable, and $\log\log t=O(\log(2+n))$ at the matched pair crossings. Indeed~\eqref{eq:elephant-ratio-identity} transfers the signed sum with bounded error and the products at those crossings remain bounded above. Under these assumptions the set satisfying both logarithmic lower bounds at all matched observations has measure zero. This implication does not apply to a comparison which restarts on each interval, to a different factor update, or to an evolution that ceases to follow the ideal sequence. For a transfer of Corollary~\ref{cor:elephant-active} the smaller $S$ must also be followed up to wall $2$, with bounded accumulated logarithmic error there. At a wall of height zero the separation in~\eqref{eq:rolling-geometry} forces every other height to exceed $\fsub(\vatot)$, so the active lower bound is necessary in~\eqref{eq:rolling-coefficients}. In particular it does not establish failure of the Einstein rolling conditions. A proof using the latter must identify the actual observations requiring both factors and the effect of the evolution on the accumulated signed sum.

\subsection{The cost of division by an active coefficient in dimension \texorpdfstring{$3$}{3}}
\label{subsec:elephant-rates}

\paragraph{The lower bound for active wall coefficients.}
We keep the logarithmic ridge thickness of~\eqref{eq:single-ridge-law} with exponent $\beta$ and the common switching level~\eqref{eq:common-switching}. To distinguish the two exponents, write
\bel{eq:elephant-stop}
 D=2+t,\qquad \ell_{\log}(t)=\log t,\qquad
 \hstop(t)=(\log D)^\chi,\qquad W(t)=e^{\hstop(t)},\qquad \frac12<\chi<1 .
\ee
Here $W$ is a scalar bound on an inverse coefficient, distinct from the wall potentials $W_A$. If $\rho_0\asymp L$ and $\rho^2\asymp 2+t$, Proposition~\ref{prop:elephant-uniform} with sufficiently small $c$ gives the two lower margins for $S/2,T/2$ at all solid observations with probability tending to one. The following calculations concern the deterministic estimates. They do not identify the solid observations with those of an Einstein solution.

For every fixed $p,q\geq0$ and $\epsilon>0$ one has
\bel{eq:elephant-slack}
 W(t)^p\ell_{\log}(t)^q=o(D^\epsilon),\qquad
 \frac{W(t)}{\ell_{\log}(t)^q}\longrightarrow\infty .
\ee
Both comparisons follow by taking logarithms. Here $\hsub\asymp D^{1/6}$ and $\hcomp\asymp D^{1/6}\ell_{\log}(t)^\beta$. The bounds~\eqref{eq:basic-rate-bounds}, the gap~\eqref{hsub-is-big} and the decay~\eqref{eq:triple-bracket-decay} persist. Concavity of $\hsub$ and the entrance comparison~\eqref{eq:triple-entrance} are unchanged. The first two bounds of~\eqref{eq:long-time-rate-bounds} hold and the last fails. Thus the new triple satisfies the basic admissibility requirements, while the continuation statements using the standard wall rate require a separate check. Fixed powers of $W$ multiplying $e^{-c\hsub}$ preserve rapid decay. Neither a growing power of $W$ nor the exponential of $W$ is covered by this argument.

The frame requires an integral estimate, and inversion requires comparing the positive orders with the actual incoming value.
\phantomsection\label{rates:use:30850}

\paragraph{An integral estimate for the frame.}
The proof of Proposition~\ref{prop:frame-data} used $e^{\hstop}\lesssim1+w_A\cdot\va$. A logarithmic lower bound on the wall height no longer gives this comparison. The integrated potential on each late interval gives a replacement in dimension $3$.

\begin{lemma}[Weighted potential on the remaining interval]\label{lem:elephant-tail}
Assume the integrated squeezing estimate~\eqref{intUdomplus} on every subinterval of a normal flow line and the ridge bound $\vbtot(t)\leq C(2+t)^{-\eta}$ with $\eta>0$, as follows from~\eqref{eq:squeezing-global-ridge} under its hypotheses. For every fixed $p,q\geq0$ and every $u\leq v$ in this interval one has
\be
 \int_u^v W(t)^p\ell_{\log}(t)^q\Ucal_{\dom}(t)\,dt
 \leq C_{p,q,\eta}(2+u)^{-\eta}W(u)^p\ell_{\log}(u)^q .
\ee
\end{lemma}
The lemma shows that the triangular integration in Step~2 of Proposition~\ref{prop:frame-data} still applies under its error assumptions and the indicated ridge decay. The constants inherit the constants of that decay. For the balanced family one may use $Y\lesssim1$ and $\vbtot\fsub(\vatot)\lesssim Y$ from~\eqref{eq:geometric-ridge-bounds}, with $\eta=1/6$. The argument uses no derivative of a switching time.

\begin{proof}
Split the interval at $2+t=2^j(2+u)$. The potential integral on piece $j$ is at most $C2^{-j\eta}(2+u)^{-\eta}$. By subadditivity of the power $\chi$, the ratio of the maximum weight there to the initial weight is at most
$e^{p((j+1)\log 2)^\chi}\bigl(1+((j+1)\log 2+\log(5/3))/\log 3\bigr)^q$. Here we used $t/u\leq 2^{j+1}(1+2/u)$ and $u\geq3$. The weighted geometric series converges. This also covers a last incomplete piece.
\end{proof}

\paragraph{The incoming normal speeds.}
In the notation of Lemma~\ref{lem:three-speed-tail} put $\widetilde t_i=2+l_i$, $W_i=W(l_i)$, $\ell_i=\ell_{\log}(l_i)$. We keep the hypotheses on velocities, spatial oscillation, radii and transfer errors used in that lemma. The entrance inverse bound now costs $W_i$. For geometric expansion it suffices that the positive orders of $C_i$ and its spatial oscillation be $o(1/W_i)$. This follows whenever both are bounded by $C \widetilde t_i^{-\epsilon}$ for some fixed $\epsilon>0$. A bound merely of order $o(1/\ell_i)$ would be insufficient.

\begin{lemma}[Summation with the new wall rate]\label{lem:elephant-speed}
Assume on every finite list the bounds
\be
 \mathfrak b_i\lesssim \widetilde t_i^{-1/2}\ell_i^\beta,\qquad
 U_i\lesssim\mathfrak b_i,\qquad
 U_i\leq2(\mathfrak b_i-\mathfrak b_{i+1})\quad(i<m).
\ee
Here $m$ denotes the last observed entrance, and the middle bound includes $m$. If $\|f_i\|\lesssim W_i U_i$, then for each fixed $0<\delta<1$ one has
\bel{eq:elephant-speed}
 \sum_{i=j}^m\|f_i\|\lesssim_\delta \mathfrak b_j^{1-\delta}.
\ee
\end{lemma}
\begin{proof}
The velocity upper bound and~\eqref{eq:elephant-slack} imply $W_i\lesssim_\delta\mathfrak b_i^{-\delta}$. For $i<m$ integrate $x^{-\delta}$ over $[\mathfrak b_{i+1},\mathfrak b_i]$, using its value at the right endpoint as a lower bound. The last term costs at most $C_\delta\mathfrak b_m^{1-\delta}$, which gives the result.
\end{proof}

In particular, under the logarithmic ridge bound of~\eqref{eq:velocity-change-block}, the proof of~\eqref{eq:velocity-change-tail} gives for the new threshold
\bel{eq:elephant-narval-tail}
 \sum_{\widetilde t_i\geq D,\ l_i\leq v}
 \widetilde t_i^{1-1/s}W_i^p U_i
 \lesssim_{p,s,\chi}D^{-(1/s-1/2)}e^{p(\log D)^\chi}(\log D)^{\beta/2}.
\ee
Indeed, the dyadic series acquires at most the factor $\exp(p((j+1)\log 2)^\chi)$ on block $j$, still summable against $2^{-j(1/s-1/2)}$ up to any fixed polynomial in $j$. For an unfinished passage use the entrance estimate as in~\autoref{lem:weighted-velocity-changes}. This verifies the scalar summation for the smaller cutoff~\eqref{eq:smaller-frozen-order}. It leaves the comparison of the radii in~\eqref{eq:st-transfer-iteration} open.

\paragraph{The two tests for nonlinear continuation.}
We now check the losses after an incoming derivative estimate is available. Replace only the factor due to division in the second test of~\eqref{eq:three-profile-budgets} by $W(v)$. The corresponding tests are
\bel{eq:elephant-budgets}
 \sum_{l_i\leq t}\|f_i\|M_\perp(l_i)=o_L(1),\qquad
 \sup_{t_0\leq v\leq t}\frac{W(v)H_{\rm prof}(v)}{\Xi_{\vS}(v)}=o_L(1).
\ee
In Step~2 of Proposition~\ref{prop:three-first-only} one keeps the logarithms in the count and in $|\log(-u_i)|$. The quotient rule costs $W_i(1+\widetilde t_i^{-1/2}\Lambda_{i,1})$ at a completed passage, and the current phase costs $W_i(\ell_i+\hsub(l_i))$ in addition to the term $W_iH_{\rm prof}(l_i)$. The displacement estimate uses $\log W_i\leq\ell_i$. In particular $\sum_{l_i\leq v}W_i\lesssim W(v)\qnum(v)\lesssim W(v)\sqrt{2+v}$ by the count. Thus the resulting bound is $CW(v)H_{\rm prof}(v)$ under the same phase and derivative bounds. At a last unfinished passage the entrance derivative is still required.

\begin{proposition}[Power margins in the two tests]\label{prop:elephant-budgets}
Assume the speed hypotheses of Lemma~\ref{lem:elephant-speed}, $t_0\asymp L^2$, the polylogarithmic count of Corollary~\ref{cor:logarithmic-bounce-count}, and the amplitude $\Xi_{\vS}=\deltab\hder$ with $\deltab>0$ fixed. Use the same free estimates and expansion of $M_\perp$ as in Step~2 of Lemma~\ref{lem:three-speed-tail}, with inverse cost $W_i$ and summable remainders tending to zero. Suppose the numerator estimate~\eqref{eq:three-entry-numerator} holds throughout and the radius satisfies $z(l_i)\widetilde t_i^p=o(1)$ for some $p>4$. Then one obtains~\eqref{eq:elephant-budgets}.
\end{proposition}

\begin{proof}
The definition~\eqref{eq:inverse-radius-factor} and the count give
\be
 D^{5/6}\lesssim\hder(t)\lesssim D^{5/6}\ell_{\log}(t)^M
\ee
for a fixed $M$, since $\deltab t/\fsub(\deltab t)\asymp\ell_{\log}(t)^\beta$. The positive seminorm of $C_i$ through order $K_i-1$ is at most $Cz(l_i)\hder(l_i)$, which remains small after multiplication by $W_i$. Expansion about the point value and the product rule give $\Lambda_{i,1}\lesssim W_i\widetilde t_i^{5/6}\ell_i^M$ in~\eqref{eq:three-entry-log-first}. For the first test the derivative of the incoming speed costs a bounded amount before division. Reversing the finite sums in~\eqref{eq:three-weighted-projected} and applying~\eqref{eq:elephant-speed} bounds its contribution by $C_\delta\sum_j W_j\mathfrak b_j^{1-\delta}=o_L(1)$ by~\eqref{eq:elephant-slack} and the count. For the logarithmic derivative, interchange the two finite sums. The contribution at $j$ costs at most
\be
 C W_j U_j\Lambda_{j,1}\mathfrak b_j^{1-\delta}
 \lesssim W_j^2\ell_j^{M+2\beta}\widetilde t_j^{-1/6+\delta/2}.
\ee
Choose $0<\delta<1/3$. By~\eqref{eq:elephant-slack} and the count, the sum on dyadic blocks beginning at $D\gtrsim L^2$ tends to zero. For the second test the same count and monotonicity of $W$ give
\be
 \frac{W(v)H_{\rm prof}(v)}{\Xi_{\vS}(v)}
 \lesssim W(v)(2+v)^{-1/3}
 +W(v)^2\ell_{\log}(v)^{M+1+\beta/2}(2+v)^{-1/2}.
\ee
Both terms tend uniformly to zero as $L$ increases. This proves the two comparisons without deriving the incoming estimate itself.
\end{proof}

\paragraph{The two directional estimates.}
The alternative of Proposition~\ref{prop:three-pairs} permits different exponents in~\eqref{eq:three-pair-small} and~\eqref{eq:three-pair-all}. Its margins also survive the new division cost. More precisely, assume the same algebraic transfer estimates with $|I_i(v_i)|\lesssim W_iU_i$ up to rapidly decreasing errors, and the two derivative bounds there with a fixed $0<\epsilon<1/2$ (decrease it if necessary). The quadratic remainders cost at most
\be
 C\sum_i W_i^2\mathfrak b_i^2(1+\Xi_{\vS}(l_i))=o_L(1).
\ee
Replacing the earlier fields by the differentiated sums costs at most a constant times $\sum_j W_j U_j(1+\Xi_{\vS}(l_j))\mathfrak b_j^{1-\delta}$ in addition to the initial term. Both are small by the same negative powers as above. The terms involving the derivative of $u_j$ are bounded by $C\sum_j W_j\mathfrak b_j^{1-\delta}=o_L(1)$. For the two sums in~\eqref{eq:three-pair-shear} and~\eqref{eq:three-pair-torsion}, the contribution of the earlier entrance $j$ is bounded in absolute value by
\be
 C W_j^2 U_j \widetilde t_j^{1-\epsilon}\mathfrak b_j^{1-\delta}
 \lesssim W_j^2\ell_j^{2\beta}\widetilde t_j^{-\epsilon+\delta/2}.
\ee
Choose $\delta<\min(1/3,2\epsilon)$. This proves smallness after summation. The full derivative bound gives $\Lambda_{i,1}\lesssim W_i\widetilde t_i^{4/3-\epsilon}$ by the same expansion. Its contribution to the second test is at most $CW(v)^2\ell_{\log}(v)^{1+\beta/2}(2+v)^{-\epsilon}$, again small. Only the directions indicated in~\eqref{eq:three-pair-small} need the stronger exponent.

For $\beta>2$ the corresponding dyadic expression in~\eqref{eq:three-profile-dyadic} has $e^{(\log D)^\chi}$ in place of $\log D$ in front of the sum. Indeed the ratio of these exponential weights on a doubled interval is uniformly bounded. In summing from earlier blocks $B\leq D$, the extra ratio is at most $\exp((\log(D/B))^\chi)$ by subadditivity. The series with terms $(B/D)^{5/6}\exp((\log(D/B))^\chi)$ over those blocks converges uniformly. This change concerns the outside weight only. Indeed $\ehat C_i=C_i\ehat\log|C_i|$ and the inverse expansion give the two norm comparisons, since the oscillation and positive sum are small compared with the central modulus. The actual denominator $|C_i(x_*)|$ remains in each term.

\paragraph{Estimates still needed for the Einstein evolution.}
There are three distinct issues for the remaining proof.
\begin{enumerate}
\item At the reduced sections, $w\geq w_->0$ and the normal is bounded. For large $L$, $|ST|$ is consequently bounded above and separated from zero at all sufficiently late section observations, including the decaying longitudinal correction. The two signs of~\eqref{eq:elephant-limsup} then force each of $|S|,|T|$ to exceed every fixed power of $1+\log\rho$ along a subsequence. Thus under a comparison at corresponding free times with bounded logarithmic errors, comparable logarithmic scales and a polylogarithmic count, the free bound~\eqref{eq:three-zero-target} would also fail. Changing just the lower threshold would leave this difficulty. A positive power allowance as in~\eqref{eq:three-relaxed-free} with $\alpha>1/2$ is compatible with the solid growth scale for these two moduli. It does not follow for the full Gevrey norms from that calculation. The flexible amplitudes of Proposition~\ref{prop:three-functional-growth} are particularly relevant here.
\item In the proof of Proposition~\ref{prop:three-angular-orders} the positive seminorm $\ell_i^{-3}$ and the bound on the inverse give a small product with the old stop rate. With the new one the available comparison is $W_i\ell_i^{-3}\to\infty$. The geometric expansion is no longer justified by these estimates. Neither can any fixed $A_1$ absorb $W_i$ in place of the factor $\ell_i$ in~\eqref{eq:three-angular-increment}. This observation concerns the proof, not the true size of those seminorms. A sufficient local estimate would be smallness of the positive seminorm divided by the actual point value, with adequate decay for the differentiated transfer. At an auxiliary radius a contraction by $1/W_i$ gains that factor on every positive seminorm. However one would also have to compare the radii at successive entrances and control repeated losses.
\item For example, a cost $(\ell_{\log}(t)^C W^p)^m$ on an alternation of length $m$ has logarithm $m(C\log\ell_{\log}(t)+p(\log D)^\chi)$. For $p>0$ the condition $m\log\ell_{\log}(t)\leq c_2\log D$ in~\eqref{eq:three-first-alternation} alone does not bound this by a small multiple of $\log D$. A range $m\leq c(\log D)^{1-\chi}$ suffices for this particular comparison with $c$ small. The bound for the original range therefore needs an estimate of the accumulated loss, or a cancellation, before it can be reused. Likewise a fixed power of $W$ in a polynomial bound can be absorbed by an arbitrarily small increase of its exponent, whereas a growing number of such factors in the first variation~\eqref{eq:three-weak-var} has not been controlled here.
\end{enumerate}
In summary, the summations after the incoming estimates have strict margins. The derivation of those estimates on unrestricted histories, the propagation of suitable free amplitudes and the linearized estimates are separate obligations. In particular the deterministic continuation theorem with its specified standard wall rate cannot yet be applied to~\eqref{eq:elephant-stop}.

\section{From surviving spatial centers to timelike observers}\label{sec:observer-selection-three}
\subsection{Selection of spatial centers admitting rolling developments}
\label{subsec:elephant-centers}

The two theorems below are conditional. The first converts a bound on the total measure of first losses into a positive volume of spatial centers. The second transports this volume to the initial phase space of geodesics. The estimate on first losses in~\eqref{eq:elephant-total-loss} below remains to be proved for the projected data. Section~\ref{subsec:lamantin-count-law} below will apply the same selection argument on a finite interval with an explicit bound for its length. We use a single projected datum on the initial region and keep the parameter law fixed before the evolution. We first specify the possible first failures, including the failures of the velocity tests if they are not consequences of the final deterministic argument.

Choose $K$ compactly contained in the common initial region, with normalized reference volume $\nu$, and write $q$ for the projected datum. For a fixed frame bound $\Xi_{\ve}$ define the speed and the spatial radius as in Section~\ref{subsec:local-rolling-law}:
\bel{eq:elephant-radius}
 \ell(t)=3(1+\Xi_{\ve})e^{-2\hsub(t)},\qquad
 r(t)=3\int_t^\infty\ell(v)\,dv .
\ee
We use the doubled balls about each center, with the enlarged frame bound of Section~\ref{subsec:local-rolling-law}. In particular the bootstrap speed is at most $2\ell$, whereas the doubled radius has derivative $-6\ell$. This gives a strict spacelike margin for the lateral boundary. For the rates under consideration the speed is integrable, the radius is smooth and positive on finite intervals, and $2r(t_0)$ tends to zero as $L$ increases. Hence the balls are regular in the fixed reference metric and fit in the initial region uniformly over $K$.

\paragraph{First failures of the rolling conditions.}
Start with the strict initial margins. For each pair $(q,y)$ let $t_*(q,y)$ be the maximal regular observation time on the doubled balls before a first failure of one of the conditions imposed in the continuation argument. An included terminal contact is assigned to its first failure class; simultaneous failures may be counted in more than one class in upper bounds. The absence of an observed contact with a ridge does not mean that the trajectory is global. We use the following classes.
\begin{itemize}
\item A first contact with the central ridge threshold, or with the normalized-position threshold if it is tested independently. The threshold on the full ball may be taken weaker than the central threshold by a strict fixed margin, as in Section~\ref{subsec:local-rolling-law}.
\item A first loss of a coefficient required by~\eqref{eq:rolling-coefficients}, tested with a strict margin at the center sufficient to preserve the desired bounds on the ball. A loss of $C_3$ is excluded by Proposition~\ref{prop:wall-variation-before-stop} when its hypotheses hold, including the lower bounds for the active coefficients prior to the first failure.
\item A first loss of one of the remaining geometric or differential tests which is not excluded by the deterministic argument. This includes the relative spatial and linearized normal-velocity conditions~\eqref{eq:incoming-log-speed} and~\eqref{eq:incoming-linear-speed} if they are required independently of the final estimates. For the latter one must control the variations actually used in the proof, with their norm and parameter ranges specified. A bound for each fixed variation separately does not bound a failure involving their supremum.
\end{itemize}
The list is used only after establishing that finite termination of the local development without any of the included failures is impossible. In particular a change of the cutoff must be treated by the trace of the energy estimate at the old cutoff and the bounds on the additional orders, rather than regarded as a geometric stop. Coefficient zeros and near-ridge contacts of an unfinished passage are included in this convention.

We now separate the probability estimates from the continuation criterion in dimension $3$. The quantities on its right can be estimated under the same initial law by the results of Sections~\ref{subsec:elephant-ridges} and~\ref{subsec:factor-test}, or by stronger estimates which make some of these failure classes unnecessary.

\begin{theorem}[A conditional selection criterion for spatial centers in dimension $3$]\label{thm:elephant-centers}
Let $1<s_{\rm seed}<s<2$ and let $K$ have positive reference volume. Use a probability mixture of projected initial data of the type in Proposition~\ref{prop:elephant-joint-law}, with the same initial data for all centers. Assume the following conditions.
\begin{itemize}
\item On each regular stopped interval with the tested margins, the nonlinear continuation estimates in dimension $3$ give the rolling bounds through order two, a positive pointwise regularity radius on every finite slab, the strict improvement of the frame bound to $\Xi_{\ve}$ on the doubled balls, and all higher-order bounds required for Gevrey continuation. At a finite endpoint distinct from the failures listed above these bounds give the finite geometric test~\eqref{eq:finite-geometric-test} and continuation in the billiard-time gauge. The bounds for spatial oscillations transfer the strict central margins to the doubled balls. The construction uses common gauge data, and finite-time continuous dependence holds in a sufficiently high separable Sobolev topology.
\item On the joint probability space of the mixture and the independently sampled center, suppose the probability of the first geometric failure is bounded by $p_{\rm geom}$, the probability of the first coefficient failure is bounded by $p_{\rm coeff}$, and the probability of the first remaining failure by $p_{\rm rem}$. These bounds include every finite endpoint not excluded by the preceding deterministic estimates. Assume
\bel{eq:elephant-total-loss}
 p_*=p_{\rm geom}+p_{\rm coeff}+p_{\rm rem}<1 .
\ee
\end{itemize}
Then one can choose a single original conditioned Gaussian seed law and its vacuum projection such that, with positive probability, a set of centers of positive reference volume in $K$ admits pointed $s$-Gevrey rolling developments for all $t\geq t_0$. These developments agree on overlaps in the billiard gauge. More precisely, for any $0<\alpha<1-p_*$, one can obtain an event of positive probability on which the set of centers has $\nu$-measure greater than $\alpha$.
\end{theorem}

\begin{proof}
\noindent{\bf 1.} \emph{Continuation of the non-stopped solutions.} We follow the local development with fixed center on its prescribed doubled balls. The strict initial margins hold on the entire initial region. On a regular interval the first hypothesis improves the relevant bootstrap bounds, gives the speed bound $\ell$ and preserves the strict geometric margin. If the endpoint is finite and none of the included stops has occurred, the limiting radius is positive, the finite geometric test holds, and Theorem~\ref{prop:two-restart} extends the solution. This contradicts maximality. Thus a pair not belonging to any finite first-failure class gives a development for every $t\geq t_0$.

For two surviving centers the developments agree on overlaps: along a past causal curve the displacement in the fixed reference metric between $v<t$ is at most $2\int_v^t\ell$, whereas the doubled radius increases by $6\int_v^t\ell$. A first exit from either past tube is impossible. The common initial datum and uniqueness in the billiard gauge identify the two metrics and the transported variables on their intersection. The resulting union is a single development with the stated coordinate and gauge identifications.

\vskip.2cm
\noindent{\bf 2.} \emph{Measurability and probability.} On the prepared data let $f(q)$ be the normalized volume of the centers for which the development survives all the tests. The relation between the datum and the surviving center is Borel. Indeed the regular initial-value problem and its domain restrictions depend continuously on the datum and center on every finite interval with strict margins. The conditions up to $t_0+j$ are expressed by minima of continuous gaps over compact regular intervals (including the relevant switching limits), or equivalently by countable exhaustions of strict finite-time observations. Taking the intersection over integers $j\geq1$ gives the surviving relation, using the continuation conclusion of the first step to exclude unobserved premature termination. All first-failure classes here are understood to be measurable stopping events; any additional derivative test involving a supremum is taken over a countable dense set in its specified separable parameter space, using continuity of the tested quantity.

The union bound and Fubini's theorem now give
\bel{eq:elephant-fubini}
 \mathbb E(1-f)\leq p_*,
 \qquad \mathbb P(f\leq\alpha)\leq p_* /(1-\alpha).
\ee
Here the three losses are measured before any restriction to surviving centers. In particular a tie assigned to more than one upper bound does not invalidate the first inequality. The second estimate is Markov's inequality. Since $\alpha<1-p_*$, the event $f>\alpha$ has positive probability for the normalized auxiliary mixture. It follows that one of its components gives this event positive probability. Absolute continuity of the seed component with respect to the corresponding conditioned Gaussian law is preserved by the vacuum projection, by taking preimages of null sets. The survival tests use the common projected datum and the center. Thus the same event has positive probability for the projected law of this single Gaussian component. The component is fixed for all centers and all times. This proves the theorem.
\end{proof}

\paragraph{Quantitative requirements for application of the selection criterion.}
For clarity, we list the estimates that remain to establish under one and the same law, after the rates in the dimension-three continuation theorem have been fixed.
\begin{itemize}
\item For the square-root thickness and an independent position test, the bounds of Proposition~\ref{prop:elephant-ridge-bound} would give $p_{\rm geom}\lesssim M_L(L^{-1/3}+L^{-\chi}+L^{-2\delta})$. The corresponding angular comparisons and cap estimates must hold up to the earliest of all stops. If the strong ridge thickness implies the position test, the last summand is not needed; the ridge probability must then be estimated for that thickness.
\item Under the product and ratio route of Section~\ref{subsec:factor-test}, the coefficient-failure probability is bounded by the exceptional probabilities of the two conditions, plus the probability of a loss before the sampled observations if not already excluded. For example, the product contribution is at most $2\sum_{j\geq j_0}N_jB_j\sigma_j^{-1}m_j$. A direct estimate for the first losses of the required factors could replace this route and give a sharper bound.
\item The remaining stop probability must be estimated only for conditions not already improved by the deterministic continuation proof, including the relative normal-speed conditions if necessary. The error estimates have to hold also at the last entrance, even if its exit is never reached. This does not require the existence of an entrance never observed on a stopped trajectory.
\end{itemize}
The order of choices matters. For example, if the bound for $N_jB_j/\sigma_j$ is $A_L$ rather than a constant independent of $L$, one cannot send $L$ to infinity and infer smallness from $(1+j_0)^{-\zeta}$ alone. Choosing $\epsilon$ smaller to compensate for a large $A_L$ tightens the ratio condition~\eqref{eq:elephant-ratio-target} and can affect the deterministic coefficient margins. One must verify the requirements simultaneously or find a different threshold. For a positive fraction of centers,~\eqref{eq:elephant-total-loss} suffices. To obtain fractions tending to one by~\eqref{eq:elephant-fubini}, one needs $p_*=o_L(1)$. The estimate in probability in that formula is for the mixture. Absolute continuity alone transfers positivity to a Gaussian component and gives no uniform lower bound for its probability.

\subsection{Selection of timelike observers and their Kasner geometry}
\label{subsec:elephant-observers}

We apply the preceding criterion on the set of surviving centers. The passage from centers to geodesics does not use the joint law of the two initial coordinates or the estimates of the coupled wall coefficients. It uses only the common spacetime constructed for the surviving centers and the speed and momentum bounds. The geometric conclusions then require the asymptotic rolling estimates.

\begin{theorem}[Conditional probabilistic selection and Kasner geometry in dimension $3$]\label{thm:elephant-observers}
Assume the hypotheses of Theorem~\ref{thm:elephant-centers}, fix $0<\alpha<1-p_*$ and use the single law selected there for this $\alpha$. Suppose furthermore that the resulting regular rolling developments have the following properties.
\begin{itemize}
\item The estimates through order two and the rolling rates meet the hypotheses of Theorem~\ref{thm:rolling-inextendibility}. The first spatial derivatives of the metric exponents and the frame have polynomial bounds and the rates give $\hcomp,\hsub\gtrsim (2+t)^\zeta$ for some $\zeta>0$. The hypotheses of Proposition~\ref{prop:basic-bounds-frame} hold on each limiting normal line.
\item Along the surviving normal lines the corrected unfolded velocity of Section~\ref{sec:solid} is available in dimension $3$, with the following estimates: on each radial interval $D\leq\rho<2D$ its total variation and Lorentzian squared defect are $\Obig(e^{-cD^a})$ for some fixed $a,c>0$; its future energy with respect to the fixed interior point is comparable to $L^{-1}$; the reflection products have polynomial bounds in $D$. At the free ends of the passages it agrees with the unfolded physical velocity. One has $\rho^2\asymp2+t$, and the incoming and total speeds at complete reflections have inverse polynomial lower bounds.
\item On the actual intervals the free-flight and frozen-bounce comparisons of Sections~\ref{sec:approximations} and~\ref{sec:fate} apply. Each complete bounce with a reflection has a unique turn; finite switches are locally finite, no passage can continue indefinitely, and the passage lengths are bounded by a fixed polynomial of their starting time. The discarded forces and the required coefficient and coframe errors, multiplied by these polynomial costs, tend to zero exponentially in a positive power of that time. The coframe comparison must apply to the gravitational bounces as well as to the generalized Kasner epochs, with the varying frame comparison at symmetry bounces.
\end{itemize}
Then with positive probability a Borel set of future unit timelike geodesics of Liouville volume greater than $\alpha |B_1^3|\vol_{g_{\ehat}}(K)$ has pointed rolling developments for all billiard times $t\geq t_0$. One obtains a positive fraction for every fixed initial observer probability measure equivalent to Liouville volume on the common region of initial phase space containing these points. Their proper time is finite and the Kretschmann scalar is unbounded along each worldline. Their frames and dual frames converge in the spatial identification by normal flow. Each causal past admits a locally finite covering by approximate generalized Kasner domains and gravitational bounces, with possible intervening symmetry bounces. There are infinitely many gravitational bounces, and the reference velocities of successive epochs obey the exact reflection law, giving~\eqref{intro-Kasner-jump} upon normalization at the gravitational walls.
\end{theorem}

\begin{proof}
\noindent{\bf 1.} \emph{From centers to geodesics.} The smaller speed bound on the doubled tubes is $\ell(t)$ in~\eqref{eq:elephant-radius}. The Hamiltonian~\eqref{eq:observer-hamiltonian} is the Euclidean length of the vector with components $e^{-\vatot}$ and $e^{\va^i-\vatot}p(\ve_i)$. At fixed coordinate covector $p$, its spatial gradient is bounded by the gradient of this vector. Using the first derivative bounds and the inequalities $\vatot\geq\hcomp$ and $\vatot-\va^i\geq 2\hsub$ in the rolling regime, we obtain
\be
 |\dot p|\leq C(2+t)^m\big(e^{-\hcomp(t)}+e^{-2\hsub(t)}\big)(1+|p|).
\ee
The coefficient of $1+|p|$ is integrable, giving the momentum bound of Proposition~\ref{prop:liouville-surviving-centers}. The reference balls are regular and have smooth radius. The strict margin $-r'=3\ell>2\ell$ gives the spacelike lateral boundary of the smaller moving tube.

Condition the law on the positive-probability event $f(q)>\alpha$ of Theorem~\ref{thm:elephant-centers}. The surviving datum-center pairs have product probability greater than $\alpha$. By inner regularity in a separable Sobolev space times $K$, there is a compact subset of these pairs of probability greater than $\alpha$. Its fibers $E_q$ are compact and have $\nu(E_q)>\alpha$ on an event of positive probability. The geodesic Hamiltonian transports the closed unit cotangent balls over $E_q$ from $t_0+j$ to $t_0$, keeping $q$ unchanged. The images of the corresponding compact sets of triples $(q,y,p)$ are compact by continuous dependence on finite regular intervals, with the strict interior distance estimate~\eqref{eq:observer-backward-distance}. The countable limit superior of these joint compact images is Borel. Taking a fiber commutes with the countable unions and intersections defining this limit superior. For each such $q$, infinitely many of the finite geodesics therefore have exactly the same initial phase point and agree on overlaps. The images lie in a fixed compact set of finite volume by the momentum bound. Continuity from above gives the lower bound in~\eqref{eq:observer-limsup}. Conversely the limiting position and momentum lie in the closed unit cotangent balls over $E_q$. For a nonnegative continuous compactly supported function, dominated convergence and preservation of volume at finite times bound its integral under the limiting image measure by its Liouville integral. The image measure is supported on these balls, so this gives the opposite bound on its mass. This is the argument of Step~{\bf 4} of~\autoref{prop:liouville-surviving-centers}. {By the volume identity~\eqref{eq:observer-final-volume}, the initial Liouville volume of that fiber is} $|B_1^3|\vol_{g_{\ehat}}(E_q)>\alpha |B_1^3|\vol_{g_{\ehat}}(K)$ {and each phase point in the fiber determines a single future geodesic.} Its limit is some $y\in E_q$, and its moving ball of radius $r(t)$ lies inside the fixed-center doubled tube. Equivalence of the observer law to Liouville volume gives positive observer probability. The quantitative bound just obtained is in Liouville volume.

\vskip.2cm
\noindent{\bf 2.} \emph{Rolling observers and the limiting frame.} The smaller tubes contain the causal past of the worldline down to $t_0$ within the common development and inherit the rolling bounds. The assumptions of Theorem~\ref{thm:rolling-inextendibility} give finite proper time and unbounded curvature. One can also see finiteness of proper time directly from $d\tau/dt=e^{-2\vatot}/H\leq e^{-\hcomp}$, where $H$ is the Hamiltonian above. Along the limiting normal line the convergence result of Proposition~\ref{prop:basic-bounds-frame} applies. Both frame matrices have mutually inverse limits. Their oscillation between the observer position and its limit $y$ is bounded by $r(t)/3$ times the polynomial bound for their spatial gradients and tends to zero. This proves convergence along the timelike observer in the same spatial identification, without requiring convergence of the physical spatial metrics. The last conclusion of~\autoref{cor---inf-grav-boun} applies in dimension $3$ and gives infinitely many gravitational bounces.

\vskip.2cm
\noindent{\bf 3.} \emph{Exact reference reflections and approximate geometry.} Let $B$ be the corrected unfolded velocity along the limiting normal line. The variation bounds on dyadic radial intervals are summable, with tail of order $e^{-c' D^a}$ after reducing $c'$. In fact, after a time with radius $D$, the comparison $\rho^2\asymp 2+t$ keeps all later radii above a fixed multiple of $D$. Hence $B$ has a limit $B_\infty$, which is a nonzero future null vector by the bound on its future energy and the vanishing Lorentzian defect. During the epoch beginning at $t_{2k}$ set $b_{0,k}=U_k B_\infty$, where $U_k$ is the ordered product of reflections at preceding turns. Because $U_k$ has polynomial growth and $\rho(t_{2k})\asymp\sqrt{2+t_{2k}}$, the reference velocity differs from the physical velocity at this epoch's initial free time by an exponentially small error. The same holds at the next entrance; the spatial oscillations on the doubled balls have the corresponding smallness by the rolling pointwise bounds and radius. The incoming sign is preserved by this comparison since the incoming speed has an inverse polynomial lower bound. On a complete reflected passage at wall $A$ one has $U_{k+1}=R_AU_k$, and hence
\bel{eq:elephant-reference-reflection}
 b_{0,k+1}=R_A b_{0,k}.
\ee
This equality concerns the common reference limit, not the physical velocity before approximation. Direct passages without a turn, if present, make no change in the product and are not counted as reflections. The future null vectors can be normalized by their positive total components, giving the gravitational Kasner jump and a permutation at a symmetry wall.

For each free epoch take the initial position exponents $a_0(x)=\va(t_{2k},x)$ and the affine reference with velocity $b_{0,k}$. The free-flight error and the initial velocity difference multiplied by the polynomial duration give a small exponent error on the whole epoch. Under the last hypothesis the coframe estimate of Proposition~\ref{prop:rolling-Kasner-approx} gives a time-independent adapted coframe. At a gravitational bounce use the frozen solution of Proposition~\ref{prop:rolling-bounce-comparison}, with its actual entrance data and its controlled remainder; a symmetry bounce uses the varying frame of that proposition. The resulting comparisons are in the reference orthonormal frame. As in the proof of Theorem~\ref{cor:geodesic-rolling-law}, the comparison domains include the switching slices and can be extended slightly beyond them on the smaller tubes by continuity with the strict spatial inclusion. Choose these extensions sufficiently small that local finiteness of the switches yields local finiteness of the open covering. Its accuracy tends to zero along the late epochs and bounces. This completes the conditional geometric conclusion.
\end{proof}

\begin{remark}[Comparison up to the first loss of a coefficient]\label{rem:lamantin-start}
For the comparison with the frozen product, one difficulty is the first failure of a wall margin, including a failure during an unfinished passage. We give a sufficient error bound for transferring Proposition~\ref{prop:elephant-uniform} to the two coupled coefficients. Fix $1/2<\chi<1$ as in~\eqref{eq:elephant-stop}. Suppose that on the joint space of initial data and centers one can associate a single solid history to each stopped history, with image measure dominated uniformly by the prepared law of Proposition~\ref{prop:elephant-uniform}. At each test of the coupled coefficients, including the terminal test, match an observation of this same solid history with $\log L+s_{\rm r}\leq C\log t$. Write $P=ST$ and $R=\log|S/T|$, using a superscript $\circ$ for the matched values. It suffices that, outside an event of probability tending to zero, at all such tests one has
\be
 \bigl|\log|P/P^\circ|\bigr|+|R-R^\circ|
 \leq 2(1-\eta)\hstop(t),\qquad 0<\eta<1 .
\ee
Here one may test at first contact with a strictly positive margin, before either factor vanishes. Indeed each individual logarithm differs from its matched value by at most $(1-\eta)\hstop(t)$. Taking $c<\eta/(2C^\chi)$ in~\eqref{eq:elephant-uniform} gives $|S|,|T|\geq e^{-(1-\eta/2)\hstop(t)}$, which absorbs the factor two in the wall coefficients and any fixed strengthening of their lower bounds for large $L$.

The ratio identity~\eqref{eq:elephant-ratio-identity} permits cancellation in this comparison. For matching wall labels at consecutive observations, set $e_i=\log|P_i/P_i^\circ|$. The contribution of the product errors to the difference of the two log ratios through observation $m$ is
\be
 \sum_{i=1}^m\epsilon_i(e_i-e_{i-1})
 =\epsilon_m e_m-\epsilon_1 e_0+
   \sum_{i=1}^{m-1}(\epsilon_i-\epsilon_{i+1})e_i .
\ee
One must also include the initial difference, the changes of the protected factors and the changes at wall $3$, where $\epsilon_i=0$. Thus the estimate to pursue is a bound for these signed errors up to the first contact, together with control between observations. We give a sufficient criterion for this comparison in Proposition~\ref{prop:lamantin-transfer} below. A comparison restarted on each interval, as in Proposition~\ref{prop:elephant-restart}, does not by itself control the correlations between intervals on an infinite horizon.

The transfer with the modified rate would also require estimates for the stopped angular law, wall $3$ and continuation in Part~II. For the standard rate we give a direct argument in Sections~\ref{subsec:lamantin-evolving} and~\ref{subsec:lamantin-count-law} below. Once the total probability of the first failures satisfies~\eqref{eq:elephant-total-loss}, Theorems~\ref{thm:elephant-centers} and~\ref{thm:elephant-observers} give the two selection conclusions.
\end{remark}

\subsection{Comparison with one geodesic up to a stopped observation}
\label{subsec:lamantin}

\paragraph{The comparison at free times.}
We now distinguish two estimates in Remark~\ref{rem:lamantin-start}. The first concerns the chambers reached by the unfolded solution. The second concerns the change in the corrected product along that solution. The distinction matters because a small displacement of an unfolded position need not by itself give a small error in the ratio. We work with a finite stopped history. All constants in the following estimates are independent of its final time.

Write $d=\rho$, $d_0=\rho(t_0)$ in this subsection only, $P_*= \va(t_0)/d_0$, and $U$ for the ordered product of reflections at turns as in~\eqref{eq:unfolded-incoming}. In this subsection we use the logarithmic ridge thickness and the stop rate~\eqref{eq:elephant-stop}. In particular the conclusion for $\hstop(t)=(\log(2+t))^\chi$, $1/2<\chi<1$, cannot be used to deduce the stronger coefficient margins for a stop rate of order $\log\log t$. We specify the deterministic estimates used here, since Proposition~\ref{prop:unfolded-cap} concerns other dimensions.
\begin{enumerate}
\item The initial unit position stays in a fixed compact subset of the chamber interior, $d_0\asymp L$, $d^2\asymp 2+t$, $Y=-G(\va,\vb)\asymp1$, and $\vb$ is future causal. We have $|\va|/d+d|\vb|\leq C(1+\log d)^M$. The latter estimate follows from~\eqref{eq:geometric-ridge-bounds} with logarithmic thickness and the radial bounds. The number of passages meeting $R\leq d<2R$ is bounded by $C(1+\log R)^M$ as in Corollary~\ref{cor:logarithmic-bounce-count}. A passage has comparable entrance and observation radii. The exponent $M$ may increase in the proof.
\item Use nonnegative heights, with every non-reflected passage treated as a free flight only when its integrated force and transfer are rapidly decreasing. On a passage the single-wall equations of~\eqref{eq:unfolded-incoming} hold with rapidly decreasing force error and rapidly decreasing time derivative of the active coefficient. The normal amplitude $\mu$ has an inverse polynomial lower bound. The constraint defect after removal of the active potential is rapidly decreasing. At the switches and on the free portions all potentials are rapidly decreasing, and on the free portions so is the force. The active coefficient and its inverse are polynomially bounded. Rapid decay here means $O_N(d^{-N})$ for every fixed $N$, uniformly on the stopped interval.
\item At a tested free point all heights are at least $c d^{1/3}$, as at switching levels in~\eqref{eq:common-switching}. We use the comparison only at such points, including the initial point. A free point is allowed to be a switching endpoint.
\end{enumerate}

\begin{proposition}[The chamber at every free observation]\label{prop:lamantin-chamber}
Under these estimates one can choose a common future null vector $p$ with $-G(P_*,p)\asymp L^{-1}$ and a unit spacelike normal $N$ to $P_*,p$ such that
\bel{eq:lamantin-distance}
 |G(\va,UN)|\leq C(1+\log d)^M,\qquad
 \bigl|G(\va,Up)-G(\va(t_0),p)\bigr|
 \leq C L^{-1}(1+\log L)^M .
\ee
At every tested free point the geodesic starting from $P_*$ towards $p$ meets the interior of the chamber $U^{-1}\mathcal C$, where $\mathcal C$ denotes the original chamber, at a parameter $s\geq0$ with $|s-\log(d/d_0)|=o_L(1)$. The hyperbolic distance there from the unfolded position to the geodesic is at most $C(1+\log d)^M/d$.
\end{proposition}

\begin{proof}
\noindent{\bf 1.} \emph{The choice at the terminal time.}
Put $q=U^{-1}\va/d$. Between turns its hyperbolic speed is at most $\dot d/d$ by causality. We count one change of chamber at each turn. At any zero of $v=w_A\cdot\vb$, $\dot v=\mu^2$ up to rapid errors, so there is at most one turn. At a turn the height $z=\log(2|C_A|/\mu)$ is $O(1+\log d)$ and the jump of $q$ has length at most $C|z|/d$ by the reflection formula preceding~\eqref{eq:unfolded-jumps}. The jumps sum to $O(L^{-1}(1+\log L)^M)$. Consequently $|q|\leq Cd/L$. Factoring $U$ through boosts at $q$ and $\va/d$, as in the proof of Proposition~\ref{prop:unfolded-cap}, gives polynomial bounds on both $U$ and $U^{-1}$.

Use the corrected unfolded velocity $B$ of~\eqref{eq:unfolded-cutoff}. Where the cutoff is one, the single-wall identities give rapid decay of $\dot B$ and $G(B,B)$. On the transition region $\mu-|v|=4C_A^2e^{-2z}/(\mu+|v|)$, where $v=w_A\cdot\vb$, so the correction and its derivative are rapidly decreasing. There is no jump at a turn. Thus the total variation on the part of the history after radius $d$ is rapidly decreasing in $d$, by integration on dyadic intervals of duration $O(d^2)$. At the terminal point project $B$ to the future null cone by keeping $-G(P_*,B)$ and normalizing the spatial direction at $P_*$. This component is comparable to $1/L$ initially and throughout by the variation bound. The resulting $p$ satisfies $B-p=O_N(d^{-N})$ at every earlier radius. In particular at free points $\vb-Up$ is rapidly decreasing. Freezing the initial direction instead would leave an error measured only at scale $L$.

\vskip.2cm
\noindent{\bf 2.} \emph{Two scalar estimates.}
On each branch of a turn, $\vb-Up$ is a scalar multiple of $w_A$ up to rapid errors. The absolute integral of this scalar on a passage is bounded by a constant. Indeed its modulus is at most $(\mu-|v|)/2$ up to rapid errors. We use
\be
 0\leq\mu-|v|=\frac{\mu^2-v^2}{\mu+|v|},
 \qquad \dot v=\mu^2-v^2+O_N(d^{-N}).
\ee
The amplitude varies by a rapidly decreasing amount, and $|v|\leq\mu$. Integration with the minimum of $\mu$ in the denominator proves the bound, including on an incomplete passage. Moreover $|Up|\lesssim (1+\log d)^M/d$ throughout, since $\mu\lesssim|\vb|$ up to rapid errors by the constraint and the fixed wall normal. Thus the continuous change of $G(\va,Up)$ costs $C(1+\log d)^M/d$ per passage by nullity. Its jump costs $|zG(w_A,U_{-}p)|$ at most. Summation gives the second estimate of~\eqref{eq:lamantin-distance}.

Put $J=G(\va,UN)$. On continuous portions the contribution of $Up$ to $\dot J$ vanishes. At a turn the jump is $-zG(w_A,U_{-}N)$. Resolving the two vectors along $\va/d$ and its positive definite orthogonal complement gives
\be
 |G(w_A,UN)|\leq
 |zJ|/d^2+\sqrt{2+z^2/d^2}\sqrt{1+J^2/d^2}
 \leq C(1+\log d)^M(1+|J|/d).
\ee
Consequently on a dyadic interval the increase of $|J|$ is at most $C(1+\log R)^M$ times one plus the supremum of $|J|/R$ there, including both traces of jumps. Absorb the supremum term for large $R$. The resulting multiplier of the initial value is $1+O((1+\log R)^M/R)$, whose products are uniformly bounded. Since $J(t_0)=0$, summing the additive terms proves the first estimate.

\vskip.2cm
\noindent{\bf 3.} \emph{The chamber.}
The orthogonal projection of $q$ to the geodesic is
\be
 q_*=\frac{q-(J/d)N}{\sqrt{1+(J/d)^2}},\qquad
 e^{-s}=\frac{-G(q_*,p)}{-G(P_*,p)}.
\ee
The distance is $\operatorname{arsinh}(|J|/d)$. The second estimate of~\eqref{eq:lamantin-distance} gives the stated parameter comparison since $-G(\va(t_0),p)\asymp1$. The distance from $q$ to each bounding hyperplane of its chamber at a tested point is at least $\operatorname{arsinh}(c d^{-2/3}/\sqrt2)$. This exceeds the projection error for large $L$. Hence $q_*$ lies in the same chamber. If $s<0$, then $|s|=o_L(1)$ and the compact initial margin places $q_*$ in the initial chamber. In that case use $s=0$ for the chamber visit. The distance estimate concerns the full geodesic, and also the forward ray in this last case since in the initial chamber before any turn $J$ and the change of $G(\va,p)$ on a free flight are rapidly decreasing. Indeed a first turn requires hyperbolic travel bounded below by the initial margin, and therefore $\log(d/d_0)$ bounded away from zero.
\end{proof}

\paragraph{The moving derivative of the velocity.}
We take the last free observation as endpoint, even if an unfinished bounce follows. For the coefficient comparisons we work through first contact as in~\autoref{subsec:elephant-centers}. At each active passage $A$ the height is at most $2\hsub/3$. Separation in~\eqref{eq:rolling-strengthened} rules out the low-wall alternative for any other wall. Thus $|C_A|^{-1}\lesssim e^{\hstop}=d^{o(1)}$ up to contact by continuity. This is where the rolling margin, beyond the polynomial bounds used for the chamber comparison, enters the argument. All conclusions below are uniform in this choice. We write $d_i$ for the radius at a free observation, $U_i$ for the corresponding reflection product in this subsection, and $X_i=\ve_3\vb$ there. The matrices $U_i$ here are distinct from the scalar speed bounds of Lemma~\ref{lem:elephant-speed}. Include both ends of each completed passage and the free flights, denoting the last observation by $m$. In what follows $O(d^{-1+o(1)})$ means a bound $C_\epsilon d^{-1+\epsilon}$ for every fixed $\epsilon>0$, uniformly in the history. Such bounds remain summable over the observations by the count, with a tail of the same form.

\begin{lemma}[One transverse coefficient for the entire list]\label{lem:lamantin-normal}
In addition to Proposition~\ref{prop:lamantin-chamber}, assume the free first derivatives in the fixed frame are bounded by a power of $1+\log d$, as in~\eqref{eq:velocity-free-input}. Assume the velocity reflection and free flight errors and the free null constraint are rapidly decreasing through one fixed spatial derivative. Use bounded frame matrices with the changes of $\ve_3$ in~\eqref{eq:three-transfer-table} up to rapid errors. Assume initially $|\ehat\vb|\lesssim L^{-1}$ and $L\sqrt{G(X_0,X_0)}\asymp1$. Then one can choose the sign of $N$ and a single $A\asymp1$ so that
\bel{eq:lamantin-normal}
 X_i=\frac{A}{L}U_iN+O(d_i^{-1+o(1)})
 \qquad(0\leq i\leq m).
\ee
Here the free derivatives are taken at fixed times before evaluation, with no derivative of a label or a hitting time.
\end{lemma}

\begin{proof}
Freeze the coefficients of the final field $\ve_3$ in the reference frame and denote the resulting differentiation by $E_*$. At wall $3$ the change in this field is bounded by $C|u_i|/|C_i|$ up to rapid errors. By the velocity bound and~\eqref{eq:elephant-slack} this costs $O(d_i^{-1+o(1)})$. The other two walls contribute only rapid errors. Consequently
\be
 X_i-E_*\vb_i=O(d_i^{-1+o(1)}).
\ee
Freezing at the endpoint before unfolding avoids multiplication of an early change of frame by a long product of reflections.

At observation $i$ put $Z_i'=U_i^{-1}E_*\vb_i$, where the prime is a label, not a variation. Consecutive differences are rapidly decreasing by the differentiated reflection estimates, since the inverse matrices grow at most polynomially. For a completed reflection the differentiated equality here uses the actual fixed entrance and exit times on the reference line. Hence $Z_i'-Z_m'$ is rapidly decreasing in $d_i$. Also $G(Z_m',p)$ is rapidly decreasing in $d_m$ by the differentiated free constraint and Step~1 of Proposition~\ref{prop:lamantin-chamber}. Project $Z_m'$ to $p^\perp$ along $P_*$ by subtracting $G(Z_m',p)P_*/G(P_*,p)$. Call the result $Z$. The cost is rapidly decreasing in $d_m$ since $|G(P_*,p)|\asymp L^{-1}$. Therefore $E_*\vb_i-U_iZ$ is rapidly decreasing at every observation.

At the initial point the change from $\ve_3(t_0)$ to $E_*$ costs $O(L^{-2+o(1)})$ after applying it to $\vb_0$. Thus $|Z|\lesssim L^{-1}$ and $G(Z,Z)\asymp L^{-2}$. The plane $p^\perp$ is spanned by $N,p$. Choose the sign so that $Z=(A/L)N+B_*p$ with $A=L\sqrt{G(Z,Z)}>0$. Pairing with $P_*$ gives $|B_*|\lesssim1$. At free points $|U_ip|\lesssim d_i^{-1}(1+\log d_i)^M$ by Step~1 and the velocity bound. This proves~\eqref{eq:lamantin-normal}.
\end{proof}

\paragraph{The scalar term that survives the comparison.}
Write $h(X)=G(-V,X)$ as in the solid calculation, $P_i=(ST)_i$ and $Q_i=P_i-2h(X_i)$. The preceding lemma gives a comparison with a common constant $Q_m$ plus a scalar remainder. For each completed reflection $j$ at wall $1$ or $2$ put
\be
 g_j=u_j\ve_3(l_j)\log|C_j|,\qquad
 B_i=\sum_{\substack{j\text{ after observation }i\\
                     j\text{ completed by }m,\ A_j=1,2}}g_j .
\ee
The following calculation uses the actual entrance derivatives.

\begin{proposition}[A signed tail at the free observations]\label{prop:lamantin-tail}
Assume the hypotheses of Lemma~\ref{lem:lamantin-normal} and the transfers~\eqref{eq:three-transfer-table} with rapid errors through the orders used there. Suppose the shear and torsion components at entry are $O(d_i^{o(1)})$, in the sense of the convention above, and all first derivatives occurring in the discarded terms are polynomially bounded. Suppose also that the changes of the fields on the free flights are rapidly decreasing. With $w=Q_m/A$, one has
\bel{eq:lamantin-tail}
 P_i=A\bigl(w+2h(U_iN)/L\bigr)+2B_i+O(d_i^{-1+o(1)}).
\ee
The sum starts strictly after observation $i$. In particular no derivative of the active coefficient at an unfinished entrance occurs in this formula.
\end{proposition}

\begin{proof}
At a reflection at wall $1$ or $2$ the increment of $P$ is
$2\ve_3(l_j)u_j-2g_j+O(d_j^{-1+o(1)})$, by multiplying the change of the other factor by $2C_j$ in~\eqref{eq:three-transfer-table}. Indeed the algebraic terms have at least one factor $I=-u_j/C_j$, and $|I|\leq d_j^{-1+o(1)}$ up to a constant by~\eqref{eq:elephant-stop}. The reflected derivative changes $h$ by $\ve_3(l_j)u_j$ up to rapid errors at these walls. At wall $3$ the product change costs $O(d_j^{-1+o(1)})$, and $h$ is invariant under reflection of a fixed derivative. The change of field there has the same small cost by the free derivative bound. Thus the change of $Q$ is $-2g_j$ at the first two walls up to summable errors, and only the error at the third. This recovers the sign in~\eqref{eq:three-signed-increments} with an explicit tail under the present assumptions. Summing backwards gives $Q_i=Q_m+2B_i+O(d_i^{-1+o(1)})$. Substitution of~\eqref{eq:lamantin-normal} proves the formula.
\end{proof}

\paragraph{A comparison of signed sums without matching the individual reflections.}
Use the geodesic of Proposition~\ref{prop:lamantin-chamber} and the stationary values $P_i^\circ=A(w+2h(U_iN)/L)$ in the chambers of the actual free observations. We require these values to be nonzero. For the following calculation also exclude zeros in the finitely many intermediate chambers used in changing a reflection sequence. This costs zero under an absolutely continuous law in $w$ at fixed geodesic.

For each prefix, the signed sum of changes of $\log|P^\circ|$ along the actual labels equals that along the solid ray up to the corresponding chamber. Indeed the two products of reflections are equal since each chamber interior has a unique unfolding from the original chamber. Backtracking contributes zero, the reflections at walls $1,3$ commute and wall $3$ leaves $h$ fixed. The two sides of the braid at walls $2,3$ telescope with sign $-1$. These are all the relations, as in the proof of Theorem~\ref{thm:elephant-fluct}. This argument applies separately to every prefix. It does not require the projected parameters to increase or the individual contact times to agree.

At observations where the actual product is nonzero let $e_i=\log|P_i/P_i^\circ|$ and start the stationary ratio at the actual initial ratio. Assume $S,T$ have the strengthened lower margins at the preceding free points and at entry, and include the first free contact at a positive margin. At walls $1,2$ the protected logarithms change by rapidly decreasing amounts. At wall $3$ the change of $S$ costs $O(d_i^{-1+o(1)})$ by the transfer table and division by its entry modulus costs at most $O(d_i^{o(1)})$. These estimates also control the log ratio on the free flights. Therefore, uniformly in the prefix $k$,
\bel{eq:lamantin-comparison}
 R_k-R_k^\circ
 =\sum_{i=1}^k\epsilon_i(e_i-e_{i-1})+O(L^{-1+o(1)}),
 \qquad R_k=\log|S_k/T_k| .
\ee
Here free flights may be included as separate steps with sign zero. If an endpoint is tested before it is known to satisfy both lower margins, the logarithm of the protected factor still uses its own entrance bound. The assertion at wall $3$ uses the small absolute change relative to the entry value.

\paragraph{Only two random coordinates are needed.}
For a future null vector denote its endpoint by $[p]$, normalized in a fixed compact circle of null directions at an interior base point. The next argument removes the need to control a transported density of the initial position. It uses both the growing height margin at free times and the small size of the transverse coefficient.

\begin{lemma}[Changing the base point of the comparison ray]\label{lem:lamantin-base}
Keep the assumptions of Proposition~\ref{prop:lamantin-chamber}. Replace $P_*$ by any $P'$ at distance at most $c L^{-2/3}$ from $P_*$, keeping the endpoint $[p]$ fixed. For sufficiently small fixed $c>0$ the conclusions about the chambers still hold. If $N'$ is the consistently oriented unit normal of this new geodesic, then
\be
 \frac1L|U_i(N'-N)|\lesssim L^{-2/3}d_i^{-1}(1+\log d_i)^M .
\ee
\end{lemma}
\begin{proof}
Both normals lie in $p^\perp$, so $N'=N+\lambda p$ with
$\lambda=-G(P',N)/G(P',p)=O(c L^{1/3})$. At every observation $|G(\va,Up)|\lesssim1$, hence the additional transverse distance is at most $C c L^{1/3}/d_i$. This fits the chamber margin $c' d_i^{-2/3}$ by choosing $c$ small. The longitudinal parameter changes by $o_L(1)$ by the projection formula. Near the initial point the same interior margin applies. The vector estimate follows from the free velocity bound for $U_ip$.
\end{proof}

A density argument using just this shrinking neighborhood would lose a factor $L^{4/3}$. Instead we use a fixed neighborhood and start the comparison there only at late radii. The initial part of the signed sum then needs a separate estimate. We give it explicitly.

\begin{proposition}[A sufficient estimate for the first coefficient failure]\label{prop:lamantin-transfer}
Use the hypotheses of Proposition~\ref{prop:lamantin-tail} for histories stopped at their first coefficient test or at an earlier competing stop, through the last free observation. Assume $A\asymp1$ and $w=Q_m/A$ lies in a fixed compact subinterval of $(0,\infty)$. Put $b_i=\log d_i$. Suppose the number of observations with $k\leq b_i<k+1$ is at most $C(1+k)^a$ for a fixed $a\geq0$. The observations here consist of the two ends of each completed passage, the initial point and a possible terminal free test. Suppose under a single initial probability law that
\begin{enumerate}
\item the image of the restricted measure in $([p],w)$ has uniformly bounded density with respect to angular length times Lebesgue measure, without conditioning on survival,
\item except on a set of mass $o_L(1)$ the signed tails in~\eqref{eq:lamantin-tail} satisfy $|B_i|\leq C(1+b_i)^{-a-4}$ at all listed observations.
\end{enumerate}
Assume the initial moduli are bounded above and separated from zero. At an unfinished passage assume the single-wall estimates through observation, with rapid errors in the protected coefficient and the wall $3$ bounds specified below. Use the central strengthened alternative~\eqref{eq:rolling-strengthened} with a fixed factor $2/3<\vartheta<1$. Assume the deterministic bounds above hold uniformly on the stopped set. Then the probability of a first loss caused by $S$ or $T$ at the center is $o_L(1)$. The same conclusion holds if the hypotheses on the terminal coordinates are imposed only on the restricted measure of the first losses under consideration. A separate estimate for wall $3$ is required.
\end{proposition}

\begin{proof}
\noindent{\bf 1.} \emph{Late chambers and a fixed reference measure.}
Independently choose $P'$ with a smooth bounded density supported in a fixed compact set in the chamber interior. The sign of $N'$ is chosen as in Lemma~\ref{lem:lamantin-base}. The joint law of $(P',[p],N',w)$ is dominated by a fixed multiple of the invariant lifted probability used in Proposition~\ref{prop:elephant-solid-factors}, enlarging its compact interval of positive $w$ if necessary. Indeed the change from an endpoint coordinate to the unit tangent direction at $P'$ has bounded Jacobian and inverse Jacobian on this compact set. Either sign costs at most a factor two. No regularity of the original position as a function of the terminal variables is used.

Now $|\lambda|\leq CL$ in the proof of Lemma~\ref{lem:lamantin-base}. Consequently the extra distance is at most $CL/d_i$, which is $o(d_i^{-2/3})$ for $d_i\geq L^4$. At all such observations the geodesic from $P'$ visits $U_i^{-1}\mathcal C$ with parameter $s_i=\log(d_i/L)+O(1)$. Also $|U_i(N'-N)|/L\lesssim d_i^{-1}(1+\log d_i)^M$. In~\eqref{eq:lamantin-tail} we may use the stationary value $P_i^\circ=A(w+2h(U_iN')/L)$, with the same error bound. By the proof of Proposition~\ref{prop:elephant-uniform}, under the dominating measure the stationary signed sum from the start to parameter $s$ is $o((\log L+s)^\chi)$ in probability uniformly over $s\geq0$. This means convergence to zero in probability of the supremum of the normalized moduli. Also, except on a set of mass $o_L(1)$,
\be
 c(1+b_i)^{-2}\leq |P_i^\circ|\leq C(1+b_i)^2
 \qquad(d_i\geq L^4),
\ee
by the height and sublevel exclusions in Step~3 of that proof. These events hold for all chambers visited, so no additional sum over stopping times is involved.

\vskip.2cm
\noindent{\bf 2.} \emph{Before the change of base point.}
For $d_i<L^4$ use the original $N$. The unit tangent decomposition at $\va/d_i$ and~\eqref{eq:lamantin-distance} give $|U_iN|\leq C(1+\log d_i)^M$, since the boost to $\va/d_i$ has at most polylogarithmic norm. Thus
\be
 |P_i-Q_m|\leq C L^{-1}(1+\log L)^M+2|B_i|+O(d_i^{-1+o(1)}).
\ee
Since $Q_m$ is bounded above and separated from zero, the sum of $|\log|P_i/Q_m||$ over these observations is $o_L(1)$. Indeed there are at most $C(1+\log L)^{a+1}$ of them and the sum of the tail bounds is $O((\log L)^{-3})$. The same argument includes the first observation at or above $L^4$ if its radius is at most $L^5$. Apply the ratio identity with constant comparison product $Q_m$ on this initial portion. The sum of the errors from the protected factors and wall $3$ is $o_L(1)$ as in~\eqref{eq:lamantin-comparison}. Thus the log ratio remains bounded there.

For a free flight jumping across both scales, the actual products at its two ends differ by a rapidly decreasing amount in the earlier radius. The ratio has the same property under the free margins. Thus we can start the late comparison at its far end. A single completed passage cannot jump across both scales since its radii are comparable. This proves a bounded initial log ratio at the first late observation in all cases. If there is no such observation the early estimate suffices.

\vskip.2cm
\noindent{\bf 3.} \emph{All later observations.}
On the good event of Step~1, for large $L$ the relative discrepancy is less than $1/2$ and
\be
 \sum_{d_i\geq L^4}|e_i|
 \lesssim\sum_{d_i\geq L^4}(1+b_i)^2
 \bigl(|B_i|+O(d_i^{-1+o(1)})\bigr)
 \lesssim \sum_{k\geq\lfloor4\log L\rfloor}(1+k)^{-2}=o_L(1).
\ee
At this point the actual products at all listed observations are nonzero by the product comparison alone. To use~\eqref{eq:lamantin-comparison}, proceed by induction over the prefixes starting at the first late observation. At a reflection at wall $1$ or $2$ the error in the ratio identity uses only the protected factor, whose lower bound at entry is available from the preceding prefix. At wall $3$ the absolute change of $S$ divided by its incoming modulus is $O(d_i^{-1+o(1)})$ by the same incoming bound. The free errors obey the corresponding estimate. Thus we may evaluate the ratio at the new endpoint before proving its two separate lower bounds. The stationary sum between any two matched chambers is the difference of the corresponding sums from the initial chamber, by the reflection relations. Thus $|R_i|=o(b_i^\chi)$ in probability uniformly at late observations. Step~1 gives $|\log|P_i||=O(1+\log(1+b_i))$ there. Indeed $2\log|S_i|=\log|P_i|+R_i$ and $2\log|T_i|=\log|P_i|-R_i$. Since $\log(2+t_i)=2b_i+O(1)$ at observation time $t_i$, the uniform bounds give the two strict margins at the new endpoint on the same good event for every prefix. Together with Step~{\bf 2} this completes the induction. No further probability is lost at each reflection. The auxiliary choice of $P'$ does not change the probability of an actual failure, as this event is independent of that choice.

\vskip.2cm
\noindent{\bf 4.} \emph{Between observations.}
On a free flight integrate the rapidly decreasing free errors starting at its earlier end. The threshold is nonincreasing. During a bounce the active height stays below $2\hsub/3$ by Definition~\ref{def:billiard-decomposition}, hence below $\vartheta\fsub(\vatot)$ by compression. At wall $1$ the protected factor is $T$ and at wall $2$ it is $S$. The strict entry margin persists by the rapid errors. At wall $3$ the active coefficient is $C_3$ and its persistence is treated separately. For completed passages at that wall the bound used in~\eqref{eq:lamantin-comparison} follows from $|\Delta S|\leq |I|\,|\vS_1{}^3|$ up to rapid errors and the protection of $T$. The same bound up to observation follows from $|I|\lesssim |u_i|/|C_i|$ up to rapid errors and freezing $\vS_1{}^3$ there. No inactive lower bound inside the last bounce was used. This excludes a first loss of a coupled coefficient on the good event.
\end{proof}

\paragraph{The outstanding estimates.}
The two hypotheses on the stopped law in Proposition~\ref{prop:lamantin-transfer} do not follow from the initial density alone. The direction is obtained from the corrected unfolded velocity, whereas $w$ contains both the transported derivative and the terminal corrected product. In particular a small displacement of $w$ in value does not imply a density bound. For the second hypothesis a sufficient, stronger condition is
\be
 |\ve_3(l_j)\log|C_j||\lesssim d_j^{1-\delta}
 \quad(A_j=1,2),\qquad \delta>0 .
\ee
Indeed $|u_j|\lesssim d_j^{-1}(1+\log d_j)^M$ and the count then gives a power-decaying tail. The derivative estimate~\eqref{eq:three-entry-numerator} alone allows growth on the scale $d_j^{5/3}$ up to subpower factors, and does not give this gain. The signed tail in~\eqref{eq:lamantin-tail} is the weaker quantity to estimate. The angular comparison and the proof of continuation under the modified rate remain separate requirements of Theorem~\ref{thm:elephant-centers}.

\paragraph{Tests on the original parameter space.}
We give two ways of checking the preceding hypotheses without differentiating a terminal time. They are sufficient tests and are not assumed in the construction of the initial law.

\begin{corollary}[Two estimates on a stopped set of parameters]\label{cor:lamantin-check}
In the setting of Proposition~\ref{prop:lamantin-transfer}, suppose $Q_0$ lies in a fixed compact subinterval of $(0,\infty)$. Let $\mathcal B_L$ be the set of histories reaching a first loss of a coupled coefficient before any competing failure. All integrals below use the original probability, restricted to this set. Write $k_0=\lfloor\log d_0\rfloor$ and let $V_k$ be the maximum modulus of the sum of the $g_j$ over a consecutive sublist of completed reflections at walls $1,2$ with $k\leq\log\rho(l_j)<k+1$, zero for the empty list. Suppose
\bel{eq:lamantin-moment}
 \sum_{k\geq\lfloor\log(cL)\rfloor}(1+k)^{a+3}
 \int_{\mathcal B_L}V_k\,d\mathbb P=o_L(1),\qquad d_0\geq cL .
\ee
After discarding a set of mass $o_L(1)$, suppose the original law on $\mathcal B_L$ is bounded in coordinates $(\theta,w_0,\xi)$ by $C\,d\theta\,dw_0\,d\nu(\xi)$, with $\nu$ a probability measure and $w_0=Q_0/A_0$ the initial coordinate constructed as in Lemma~\ref{lem:elephant-lift}, using the actual third field at entry for $X_0$ and $A_0=L G(X_0,N_0)$ with $N_0$ the corresponding initial unit normal. Here $\theta$ is the initial angle in a fixed chart and $\xi$ collects the remaining parameters. On each slice at fixed $\xi$ suppose the map from $(\theta,w_0)$ to the terminal angle and $w$ has a uniform lower Lipschitz bound on a bounded number of measurable pieces. One may use the same test on the subset where $w$ lies in a fixed interval containing all ratios $Q/A$ allowed by the bounds on $A$ and $Q_0$ with a small fixed enlargement. Then $\mathbb P(\mathcal B_L)=o_L(1)$.
\end{corollary}

\begin{proof}
For $k\leq b_i<k+1$, the remaining list starts in that block or later, since the observations lie outside the open passages. Each later block contributes at most $V_h$. Thus, using the count and exchanging nonnegative sums, we obtain
\bel{eq:lamantin-integrated}
 \sum_i(1+b_i)^2|B_i|
 \leq C\sum_{k\geq k_0}(1+k)^{a+2}\sum_{h\geq k}V_h
 \leq C'\sum_{h\geq k_0}(1+h)^{a+3}V_h .
\ee
By Markov's inequality the left-hand side is uniformly $o_L(1)$ outside a set of vanishing mass. At $i=0$ the identity for $Q$ in Proposition~\ref{prop:lamantin-tail} now gives $Q_m=Q_0+o_L(1)$. This gives the compact range of $w$ on the remaining histories.

On each slice, the preimage in one piece of a disk of radius $r$ in the two terminal coordinates has diameter at most $Cr$. Its two-dimensional Lebesgue measure is at most $C'r^2$. Integrating the original density and using the bounded number of pieces gives the same estimate for the image measure, hence domination by area by covering open sets with squares. One must not normalize by the mass of a slice or a stopping event. In Steps~{\bf 2} and~{\bf 3} of~\autoref{prop:lamantin-transfer}, smallness of the sum on the left of~\eqref{eq:lamantin-integrated} suffices. Indeed it controls both the sum of the relative errors and their maximum, so the logarithms are defined before the ratio comparison. This proves the conclusion.
\end{proof}

A useful formulation of the second test keeps the two coordinates separate. Write $\Delta$ for differences on the same piece, $\theta_*$ for the terminal angle, and suppose
\be
 |\Delta\theta_*|\geq c_1|\Delta\theta|-\delta_1|\Delta w_0|,
 \qquad
 |\Delta w|\geq c_2|\Delta w_0|-\delta_2|\Delta\theta|,
 \qquad \delta_1\delta_2<c_1c_2
\ee
with fixed nonnegative $\delta_1,\delta_2$ and positive $c_1,c_2$. Multiplication by the inverse of the matrix with diagonal $c_1,c_2$ and off-diagonal entries $-\delta_1,-\delta_2$ gives the lower Lipschitz bound. In particular a small cross dependence of the terminal direction allows a larger dependence of the corrected product on the initial direction. For the latter coordinate the exact decomposition is
\be
 w-w_0=\frac{Q_m-Q_0}{A}+
       \frac{Q_0(A_0-A)}{AA_0}.
\ee
The proof of Lemma~\ref{lem:lamantin-normal} gives $A-A_0=O(L^{-1+o(1)})$ when $A_0$ uses the initial normal of that construction, since the free initial direction differs from the terminal unfolded direction by a rapidly decreasing amount. This controls the displacement in value. An estimate of its differences on stopped slices, including the signed sum in $Q_m-Q_0$, is still missing.

\paragraph{Reduction on each block to changes of wall.}
There is a further exact simplification of $V_k$. On a consecutive sublist indexed by $r,\ldots,s$ after omission of wall $3$, let $\sigma_j=1,-1$ at walls $1,2$, respectively. Set $v_j=\sigma_j u_j$ and $a_j=\sigma_j E_j\log|C_j|$, with $E_j=\ve_3(l_j)$. Summation by parts gives
\bel{eq:lamantin-switch}
 \sum_{j=r}^s g_j
 =a_r\sum_{j=r}^s v_j+
 \sum_{j=r+1}^s(a_j-a_{j-1})\sum_{h=j}^s v_h .
\ee
The velocity transfer used in~\eqref{eq:three-interior-correction} gives $\Delta\vb^1=-v_j$ at a complete reflection at wall $1$ or $2$ and zero at wall $3$, up to rapid errors. Every suffix weight is therefore the difference of the first velocity component at its two ends up to rapid errors. In particular its modulus is at most $Ce^{-k}(1+k)^M$ on this block, independently of the number of terms. Differentiating~\eqref{eq:three-switch-identity} at fixed times gives
\be
\begin{aligned}
 a_j-a_{j-1}
 &=\mathbf1_{\{j\in\mathcal J\}}\sigma_j E_j\log|H_j|
   +\sigma_{j-1} E_j\log|\widetilde C_{j-1}/C_{j-1}|\\
 &\quad+\sigma_{j-1}(E_j-E_{j-1})\log|C_{j-1}|,
 \qquad H_j=(ST)(l_j)/4 .
\end{aligned}
\ee
Here the labels in $\mathcal J$ are those of the full list without wall $3$. At a repeated label the first term is omitted before taking any logarithm. The last two terms include transport through wall $3$. This reduces the first test to an initial derivative on each block, changes of the spatial logarithm of the product and frame errors. The boundary term in~\eqref{eq:lamantin-switch} cannot be dropped. A pointwise bound on the product alone gives no estimate of its spatial logarithmic derivative.

\paragraph{The quotient at entry.}
There is also a direct connection with the two logarithmic transfers~\eqref{eq:log-transfer-one} and~\eqref{eq:log-transfer-two}. For the signed quotient $f_i=-u_i/C_i$ at a completed reflection the exact identity
\be
 g_i=E_i u_i+C_i E_i f_i
\ee
uses the actual coefficient, with no derivative of its inverse written separately. The two terms must be compared before taking their moduli. For example, for a spatially constant coefficient at entry they cancel exactly even when $E_i u_i$ is nonzero. A bound on $E_i f_i$ in absolute value, even of order one, would not alone imply~\eqref{eq:lamantin-moment}.

One can test this cancellation by a square integral. Let $n_k$ count the completed reflections at walls $1,2$ in block $k$, and let $G_k$ be the sum there of $|E_i u_i+C_iE_i f_i|^2$. The Cauchy--Schwarz inequality on any sublist and then on the original probability space gives
\be
 \int_{\mathcal B_L}V_k\,d\mathbb P
 \leq
 \Bigl(\int_{\mathcal B_L}n_k\,d\mathbb P\Bigr)^{1/2}
 \Bigl(\int_{\mathcal B_L}G_k\,d\mathbb P\Bigr)^{1/2}.
\ee
Thus a bound $C(1+k)^{-3a-8-\epsilon}$ for the second integral, with fixed $\epsilon>0$, suffices in view of $n_k\lesssim(1+k)^a$. Indeed the weighted series then has tail bounded by $C\sum_{k\geq\lfloor\log(cL)\rfloor}(1+k)^{-1-\epsilon/2}$. The signed estimate~\eqref{eq:lamantin-switch} allows cancellation between distinct entrances as well. The scalar recursion alone gives neither this square integral estimate nor the required control of the two terminal coordinates. In Section~\ref{subsec:lamantin-evolving} below we estimate the ratio directly, allowing the corrected product to grow.

\section{Logarithmic derivatives during a long excursion}\label{sec:three-logs}
\subsection{The two logarithms at successive reflections}
\label{subsec:lamantin-evolving}

\paragraph{Values of the coefficients and positive orders of their logarithms.}
We first estimate the velocity and its spatial derivatives at the switching times. We keep $S$ and $T$ themselves at order zero. For the derivatives transferred to the next wall we use
\bel{eq:lamantin-logs}
 \sigma=\log|S|,\qquad \tau=\log|T|,\qquad
 L_1=\tau,\quad L_2=\sigma,\qquad
 \sigma+\tau=\log|ST|,\quad \sigma-\tau=\log|S/T|.
\ee
The indices of $L_A$ refer to the walls. Thus the derivative at wall $1$ falls on $\tau$ and changes $S$, while at wall $2$ it falls on $\sigma$ and changes $T$. The first alternative of~\eqref{eq:rolling-coefficients} may allow the inactive coefficient to vanish. We therefore begin with the logarithms at the respective active entrances. We shall estimate their positive orders without summing the absolute values of all the terms in the reconstruction~\eqref{eq:st-log-individual}.

\paragraph{Two consecutive active entrances.}
Number an alternation locally from $1$ to $m$. Let $C_i=C_{A_i}(l_i)$ for $i\geq1$ and let $C_0$ be the other coefficient at $l_1$. As in~\eqref{eq:st-log-entrances}, write $G_i=\log|C_i|=L_{A_i}(l_i)-\log 2$ for $i\geq1$ and $\widetilde H_i=C_{i-1}C_i$. We take derivatives at fixed times and evaluate them at $x_*$. We use a common field $X$ on this list. With $E_i$ as in~\eqref{eq:st-log-entrances}, we write the transfer~\eqref{eq:st-log-traces} in the form
\bse
\bel{eq:lamantin-log-source}
 \phi_i=Xu_i+\mathfrak e_i,\qquad
 2(\widetilde H_{i+1}-\widetilde H_i)=\phi_i-u_i XG_i .
\ee
The error $\mathfrak e_i$ includes the algebraic contributions, the errors of transport and $(E_i-X)(u_i)-u_i(E_i-X)G_i$. With the scalar sum $V_{bh}=\sum_{h\leq j<b}(-1)^{j-h}u_j$ we obtain
\bel{eq:lamantin-log-pair}
 \widetilde H_b=\widetilde H_1+\frac12\sum_{j<b}Xu_j-\frac12 V_{b1}XG_1
 +\frac12\sum_{j<b}\mathfrak e_j
 -\frac12\sum_{2\leq h<b} V_{bh}X\log|\widetilde H_h| .
\ee
\ese
Indeed $G_{i-1}+G_i=\log|\widetilde H_i|$ for $i\geq2$. Substituting~\eqref{eq:st-log-individual} before summation gives~\eqref{eq:lamantin-log-pair}, the formula~\eqref{eq:st-log-paired} with the change to $X$ included in the errors. The speeds enter only as multipliers in the last sum. For the actual traces, Lemma~\ref{lem:st-log-actual} controls the error in using the affine sequence and the first frame in the two sums of~\eqref{eq:st-log-forcing}. In~\eqref{eq:lamantin-log-source} we include the additional difference from $X$ explicitly.

For $2\leq i<m$ we recover the individual logarithms by using the difference between two visits to the \emph{same} wall. In the algebra of spatial jets denote the positive orders of $v$ by $[v]_+=v-v(x_*)$, and set $Y_i=[G_{i-1}+G_i]_+$. Since $e^{-Y_i}\widetilde H_i=\widetilde H_i(x_*)$, we have
\bel{eq:lamantin-log-exact}
 [G_{i+1}-G_{i-1}]_+
 =\log\Bigl(1+
 \frac{[e^{-Y_i}(\phi_i-u_i XG_i)]_+}{2\widetilde H_{i+1}(x_*)}\Bigr).
\ee
Indeed $\widetilde H_{i+1}/\widetilde H_i=C_{i+1}/C_{i-1}$. Dividing this quotient by its value at $x_*$ gives a jet with constant term one, even when the signs at the two visits differ. The logarithm is a finite series at every finite order. Neither calculation takes the logarithm of $\widetilde H_1$.

\paragraph{A common radius for the positive orders.}
Use the numbers of derivatives in~\eqref{eq:three-backward-orders}, decreasing by one at each step. Write $p_i$ for the order available at $i$, with $p_{i+1}=p_i-1$ and $p_m\geq1$. For a fixed list of fields containing $X$, we use sums over ordered derivatives with weights
\bel{eq:lamantin-log-weights}
 W_k(r)=\frac{r^k}{k!}\prod_{h=1}^k\max(1,h/B)^{1-s_*},\qquad B\geq1 .
\ee
Here $B$ is fixed on the alternation. We write $|v|_{r,+}$ for the positive sum and $\|v\|_r=|v(x_*)|+|v|_{r,+}$. At an incoming radius the order is $p_i$ and at an outgoing radius it is $p_i-1$, except in differences at the same order as specified below. For a list of jets the maximum of the absolute values is taken separately for each ordered derivative before summation, including order zero in a full norm.

For $2\leq i\leq b\leq m$ let $P_{b,i}$ be the right-hand side of~\eqref{eq:lamantin-log-pair} with only the last two sums restricted to indices strictly below $i$. Thus $P_{i,i}=\widetilde H_i$. The initial list uses the incoming data, the velocity derivatives throughout the alternation and $\mathfrak e_1$ alone among the errors. As in Lemma~\ref{lem:st-log-pair-radius}, one new derivative enters at each update. We use the two positive sums
\be
 N_i(r)=|(P_{b,i})_{i\leq b\leq m}|_{r,+},\qquad Z_i(r)=|G_{i-1}|_{r,+}+|G_i|_{r,+}.
\ee
The first sum preserves cancellation in the alternating sums of speeds. The second keeps the individual logarithms when passing to the next alternation.

\begin{proposition}[Simultaneous estimates for the product and the two logarithms]\label{prop:lamantin-log-radius}
Consider the transfers~\eqref{eq:lamantin-log-source} on an alternation in dimension $3$ with $C_i(x_*)\ne0$ for $i\geq1$ and $|\widetilde H_i(x_*)|\geq a>0$ for $i\geq2$. For $2\leq i<m$ take $\mathcal R=\mathcal R_i$, $r=\mathcal R_{i+1}$ satisfying
\bel{eq:lamantin-log-radius}
 \mathcal R\geq (1+1/B)r,\qquad
 \mathcal R-r\geq \frac M a\,\|(V_{bi})_{i<b\leq m}\|_r
\ee
with $M$ sufficiently large. If $N_i(\mathcal R)\leq a/4$ and $Z_i(\mathcal R)\leq1$, then one has
\bse
\bel{eq:lamantin-log-product-bound}
 N_{i+1}(r)\leq N_i(\mathcal R)+\frac12|\mathfrak e_i|_{r,+}.
\ee
For a fixed sufficiently small $c_1>0$, whenever
$|\phi_i|_{r,+}+|\phi_i(x_*)|N_i(\mathcal R)/a\leq c_1 a$, one also has
\bel{eq:lamantin-log-individual-bound}
 Z_{i+1}(r)\leq Z_i(\mathcal R)
 +\frac{C}{a}\Bigl(|\phi_i|_{r,+}+|\phi_i(x_*)|\frac{N_i(\mathcal R)}a\Bigr).
\ee
\ese
All constants are independent of $m,B,p_i$. In particular the velocity derivative in the second estimate multiplies the normalized positive orders of the product. The estimate for the individual logarithms is additive once the positive orders of the products are controlled.
\end{proposition}

\begin{proof}
\noindent{\bf 1.} \emph{One derivative and the product.}
The weights satisfy $\binom{k}{h}W_k(r)\leq W_h(r)W_{k-h}(r)$. Write $q=r/\mathcal R$. For $k\geq1$ we have
\be
 k(1-q)q^{k-1}\max(1,k/B)^{s_*-1}\leq C_{s_*}(1-q^k).
\ee
For $k\leq B$ this follows by summing a geometric progression. For $k>B$, $k(1-q)\geq1/2$ and $k/B\leq2k(1-q)$, so exponential decay of $q^{k-1}$ gives the result. Hence, comparing positive sums through $p_i$ at both radii, we obtain
\bel{eq:lamantin-log-shift}
 \|Xv\|_{r,p_i-1}\leq
 \frac{C}{\mathcal R-r}\bigl(|v|_{\mathcal R,p_i,+}-|v|_{r,p_i,+}\bigr).
\ee
The difference for $\widetilde H_i=P_{i,i}$ is bounded by the difference for $N_i$ through the same orders. Expansion at the incoming value gives $\|1/\widetilde H_i\|_r\leq2/a$. At every $b>i$ we have
\be
 P_{b,i+1}=P_{b,i}+\frac12 \mathfrak e_i-\frac12 V_{bi}\frac{X\widetilde H_i}{\widetilde H_i}.
\ee
Thus the last term in the norm of the list costs at most half the difference for $N_i$ by~\eqref{eq:lamantin-log-radius}. Dropping the entry $b=i$ and restricting to $p_i-1$ can only decrease the norm. This proves~\eqref{eq:lamantin-log-product-bound}.

\vskip.2cm
\noindent{\bf 2.} \emph{The two individual logarithms.}
Here the useful identity is $e^{-Y_i}=\widetilde H_i(x_*)/\widetilde H_i$. Its full norm is at most two and its positive sum is at most $2N_i(\mathcal R)/a$. Write $\mathcal D_i=Z_i(\mathcal R)-Z_i(r)$ through the same incoming order. Since $V_{i+1,i}=u_i$, by~\eqref{eq:lamantin-log-shift} the argument added to one in~\eqref{eq:lamantin-log-exact} has norm bounded by
\be
 \frac{C}{a}\Bigl(|\phi_i|_{r,+}+|\phi_i(x_*)|\frac{N_i(\mathcal R)}a\Bigr)
 +\frac{C}{M}\mathcal D_i .
\ee
This is at most $1/2$ for $c_1$ small and $M$ large. Its logarithm costs at most twice this bound. Adding the unchanged positive orders of $G_i$ and using $Z_i(r)=Z_i(\mathcal R)-\mathcal D_i$ absorbs the term with $\mathcal D_i$. The estimate uses the derivative of order $p_i$ only at entry and proves~\eqref{eq:lamantin-log-individual-bound}.
\end{proof}

\paragraph{The first step and a change of alternation.}
To start the two estimates one uses $2\widetilde H_2=2\widetilde H_1+\phi_1-u_1XG_1$, followed by $G_2=\log|\widetilde H_2|-G_1$. This requires the value of $C_0$ and its derivatives, with no division by $C_0$. An isolated visit requires only its own active logarithm. At wall $3$ the change of $S$ is $-I\vS_1{}^3$ up to the transfer errors, $T$ is protected, and $E$ changes by $I\ve_2$. We use these equations before starting the next list, restricting the radius to the one actually available there. If the next label repeats the last one, we cannot identify the product of the two consecutive active values with $ST/4$.

\paragraph{The product and the ratio at order zero.}
We return to the full history with global indices, $\widetilde t_i=2+l_i$, $\ell_i=\ell_{\log}(l_i)$ and $i_0$ the first entrance for which $\widetilde t_i\geq L^8$. Fix the last entrance $m$. Freeze $\ve_3(l_m,x_*)$ in the reference frame to obtain $X$, and put $\zeta=\Omega_X^2/(2Y)$ there as in Step~{\bf 1} of Proposition~\ref{prop:three-block-entrances}. We now use $H_i=(ST)(l_i,x_*)/4$, with the factors taken at the same time. On an alternation the difference from $\widetilde H_i$ at internal changes is rapidly decreasing by protection of the preceding coefficient and the free estimates.

The maximum in~\eqref{eq:lamantin-moment} includes every single reflection. Moreover, Step~{\bf 5} of Proposition~\ref{prop:three-block-entrances} gives the same sign for the leading angular contributions at both walls. We therefore allow the corrected product to change throughout the history. We first remove the term linear in the velocity derivative from the ratio. We then compare the contributions of pairs of reflections taken in the two possible orders.

At the successive free points on the reference line we write
\bel{eq:lamantin-moving}
 H=\frac{ST}{4},\qquad K=H-\frac12 Xh(\vb),\qquad
 b=-\frac12 X\vb^1,\qquad R=\log|S/T| .
\ee
Here $h(\vb)=2\vbtot+\vb^1$, $b$ is a scalar, and $4K$ is $Q$ with the derivative frozen in the field $X$. A step at wall $1$ or $2$ includes the following free flight, if present. With $\epsilon_i=1,-1$, respectively, the reflection law gives, up to rapidly decreasing errors,
\bel{eq:lamantin-compensate}
 \Delta_i H=\delta_i+\Delta_i K,\qquad
 \Delta_i b=\epsilon_i\delta_i,\qquad
 \Delta_i R=\epsilon_i\Delta_i\log|H|,\qquad \delta_i=\frac12 Xu_i .
\ee
The last relation uses the protection of $T$ at wall $1$ and of $S$ at wall $2$. We use it only at free ends where the logarithms exist. At wall $3$ both $h(\vb)$ and $\vb^1$ are invariant under the reflection.

\paragraph{A correction for each of the two walls.}
The change in the correction when the wall changes is even in $b$. On a whole alternation its cost is quadratic in the size of the velocity derivative, independently of the number of reflections.

\begin{lemma}[Cancellation on an alternation]\label{lem:lamantin-even}
Consider consecutive steps $r\leq i<s$ alternating between walls $1$ and $2$. Assume~\eqref{eq:lamantin-compensate} exactly, with $\delta_i$ affine in $i$ and $b_{i+1}=-b_i$ at wall $1$. Suppose that $|H_i|\geq p>0$ and $|b_i|\leq a\leq p/4$ at every end. For each sign one sets
\bel{eq:lamantin-two-corrections}
 R^\epsilon_i=R_i+\epsilon\log|1-\epsilon b_i/H_i|,\qquad \epsilon=\pm1 .
\ee
Then one has
\bel{eq:lamantin-even}
 \Bigl|R^+_s-R^+_r-
 \sum_{i=r}^{s-1}\epsilon_i\log\Bigl|1+\frac{\Delta_i K}{H_i-\epsilon_i b_i}\Bigr|\Bigr|
 \lesssim \frac{a^2}{p^2}\Bigl(1+\frac1p\sum_{i=r}^{s-1}|\Delta_i K|\Bigr).
\ee
The same estimate holds on every subinterval with the corresponding endpoints.
\end{lemma}

\begin{proof}
The identities in~\eqref{eq:lamantin-compensate} give
\be
 \Delta_i R^{\epsilon_i}=\epsilon_i\Delta_i\log|H-\epsilon_i b|
 =\epsilon_i\log\Bigl|1+\frac{\Delta_i K}{H_i-\epsilon_i b_i}\Bigr|,
 \qquad R^+-R^-=\log(1-b^2/H^2).
\ee
Thus we only need the sum of the changes of the last expression at wall $2$. The difference $b_{i+2}-b_i=\epsilon_i(\delta_i-\delta_{i+1})$ is constant on each parity class. In the reflection law at wall $1$ we also have $b_{i+1}=-b_i$, since $u_i=2\vb^1$. Consequently the total variation of $b^2$ is at most $Ca^2$. Indeed the values immediately after successive visits to wall $2$ form an arithmetic progression in $[-a,a]$, and wall $1$ preserves the square. A possible first unpaired change costs at most $a^2$.

To estimate the variation of $H^{-2}$ we extend it to $f(y)=\max(p,|y|)^{-2}$ on the real line. This function has total variation $2/p^2$ and Lipschitz constant $2/p^3$. On either of the at most two intervals where $\delta_i$ has fixed sign, the sum of the integrals of $|f'|$ along the steps from $H_i$ to $H_{i+1}$ is bounded by the total variation of $f$ plus twice the integrals along the steps in the reverse direction. This follows by telescoping a primitive of $|f'|$. The total length in the reverse direction is at most $\sum|\Delta_i K|$. Thus the total variation of $H^{-2}$ is at most $C p^{-2}(1+\sum|\Delta_i K|/p)$. The product rule for differences and the Lipschitz bound for $\log(1-x)$ on $[0,1/16]$ give~\eqref{eq:lamantin-even}.
\end{proof}

\paragraph{The angular contribution on the observed history.}
We now use the logarithmic thickness with $\beta>0$ and the estimates of Section~\ref{subsec:three-quadratic} with their original margins. Let $D(i)$ be the power of two with $D(i)\leq \widetilde t_i<2D(i)$. With the earlier velocity sum $\mathcal V(D)$ of that proposition set
\bel{eq:lamantin-masses}
 \Gamma_D^2=1+\zeta\mathcal V(D),\qquad
 M_D=\sum_{\substack{i_0\leq i<m,\ D(i)=D\\ A_i=1,2}}\sqrt{\widetilde t_i}\,|u_i|,
 \qquad \Gamma_*=\Gamma_{D(m)} .
\ee
The sum defining $\mathcal V$ uses the earlier dyadic intervals, while $M_D$ uses only the completed steps in the indicated range. Write $c$ for the small constant in the count condition~\eqref{eq:three-local-count} or its directional version~\eqref{eq:three-direction-count}. The constants are uniform for small $c$ and sufficiently large $L$ depending on $c$.

The following consequence of the proof in Part~II explains why comparison with a single terminal value in~\eqref{eq:lamantin-tail} can become too restrictive.

\begin{proposition}[Growth of the corrected product at the center]\label{prop:lamantin-drift}
In dimension $3$ let a pointed rolling development satisfy the hypotheses of Proposition~\ref{prop:three-block-entrances}, allowing the count condition of Corollary~\ref{cor:three-direction-count}, through the entrance $m$. For the fixed field $X$ in~\eqref{eq:lamantin-moving}, one has $|H_i|\asymp |K_i|\asymp\Gamma_{D(i)}$ for $i_0\leq i\leq m$ and
\bel{eq:lamantin-drift}
 K_m^2-K_{i_0}^2
 =\frac{\zeta}{2}
   \sum_{\substack{i_0\leq h<i<m\\ A_h+A_i=3}}
   (l_h-t_0)|u_h u_i|
 +O\bigl((c+o_L(1))\Gamma_*^2\bigr).
\ee
In the sum the two possible orders of the walls have the same sign. The last entrance contributes no outgoing velocity.
\end{proposition}

\begin{proof}
\noindent{\bf 1.} \emph{The estimates used from Part~II.}
In this proof and the next one write $\gamma_i=\Gamma_{D(i)}$. By Steps~{\bf 1}, {\bf 6} and~{\bf 7} of Proposition~\ref{prop:three-block-entrances}, including the comparison of the angular coefficients in Corollary~\ref{cor:three-direction-count}, we have
\bse
\bel{eq:lamantin-count-use}
 \frac{\sqrt\zeta\, n_D}{\Gamma_D}\lesssim c+o_L(1),\qquad
 1+\zeta\log D\lesssim\Gamma_D^2,\qquad
 |H_i|\gtrsim\gamma_i,\qquad |H_i-K_i|\lesssim(c+o_L(1))\gamma_i .
\ee
Here $n_D$ counts all entrances in the interval through $m$. The logarithmic estimate is needed only on occupied intervals. The last estimate follows from the bound on $X\vb$ in Euclidean components in Step~{\bf 7}, using the counts on the present and preceding intervals. Since $\sqrt{\widetilde t_i}|u_i|\lesssim1$, we have $M_D\lesssim n_D$ and $\Gamma_{2D}^2-\Gamma_D^2\geq\zeta M_D^2$. The increase on each interval through $m$ is at most $C(c+o_L(1))^2\Gamma_D^2$, with the final interval truncated at $m$. We deduce
\bel{eq:lamantin-mass-sum}
 \sum_{D\leq D(m)}\frac{\zeta M_D^2}{\Gamma_D^2}
 \lesssim 1+\log\Gamma_* .
\ee
\ese
Indeed the summands before the final interval are bounded by $C\log(\Gamma_{2D}/\Gamma_D)$.

At walls $1,2$ put $J_{A,i}=H_i X\log|C_{A,i}|$ for $A=1,2$. We use the following formulas from Steps~{\bf 3}--{\bf 5} and~{\bf 7} of the same proof, writing $e_i$ for the algebraic, frame and discarded errors. For some fixed $\alpha>0$ we have
\bse
\bel{eq:lamantin-K-step}
 \Delta_i K=\frac{|u_i|}{2H_i}J_{A_i,i}+e_i,\qquad
 |e_i|\lesssim \widetilde t_i^{-\alpha},\qquad |\Delta_i K|\lesssim L^{-1/2}+\widetilde t_i^{-\alpha}.
\ee
At wall $3$ only $e_i$ occurs. The last bound follows from $|u_i X\log|C_{A_i,i}||\lesssim 1/\chi_i$ for the scale $\chi_i\gtrsim\sqrt L$ of~\eqref{eq:three-speed-loss}. At the coupled walls we have
\bel{eq:lamantin-J-step}
 J_{A,i}=\frac{\zeta}{2}
 \sum_{\substack{i_0\leq h<i\\ A_h=3-A}}(l_h-t_0)|u_h|+\mathcal E_{A,i},
 \qquad
 \sum_{\substack{i_0\leq i<j\\ A_i=1,2}}
 |u_i|\,|\mathcal E_{A_i,i}|
 \lesssim (c+o_L(1))\gamma_j^2
 \quad(j\leq m).
\ee
\ese
In the last inequality Step~{\bf 5} applies to every prefix with the \emph{same} frozen field. The sum of the squared masses through $j$ multiplied by $\zeta$ is bounded by $C\gamma_j^2$ by~\eqref{eq:lamantin-count-use}. To see the sign, the derivative of the passive coefficient contains $X(u_i/C_i)/2$. Multiplication of its next derivative by the protected coefficient gives $X^2u_i/2$ plus terms involving positive orders of $\log|C_i|$. The angular projection gives $X^2u_i=-\zeta(l_i-t_0)u_i+O(\widetilde t_i^{1/6})$ and $u_i<0$. This computation is the reason for differentiating the quotient before estimating its two factors.

\vskip.2cm
\noindent{\bf 2.} \emph{Summing the increments.}
For each prefix the nonnegative pair sum in~\eqref{eq:lamantin-drift} without $\zeta/2$ is bounded by
\be
 C\sum_{B\leq D\leq D(j)} (B/D)^{1/2}M_B M_D
 \lesssim\sum_{D\leq D(j)}M_D^2 .
\ee
This follows from $l_h-t_0\leq \widetilde t_h$ and summation of a geometric series, using $2M_B M_D\leq M_B^2+M_D^2$. The use of a whole last interval in this upper bound is allowed by~\eqref{eq:lamantin-count-use}. It follows that
\bel{eq:lamantin-J-sums}
 \sum_{\substack{i_0\leq i<j\\ A_i=1,2}} |u_i|\,|J_{A_i,i}|\lesssim\gamma_j^2,\qquad
 \sum_{i_0\leq i<j}\gamma_i|\Delta_i K|\lesssim\gamma_j^2 .
\ee
The second bound uses~\eqref{eq:lamantin-K-step} and the logarithmic count, which also makes $\sum\gamma_i |e_i|=o_L(1)$ since $\Gamma_D$ grows at most as a fixed power of $\log D$. Grouping $\gamma_i$ between successive powers of two gives $\sum_{i_0\leq i<j}|\Delta_i K|\lesssim\gamma_j$. Consecutive scales are comparable across a gap since empty intervals contribute nothing. Thus $|K_j|\lesssim\gamma_j$, using the initial bounds from Proposition~\ref{prop:three-initial-jets}. The lower bound and both comparisons for $H_j$ follow from~\eqref{eq:lamantin-count-use}.

Finally we sum $2K_i\Delta_i K+(\Delta_i K)^2$. Replacing $K_i/H_i$ by one costs $O((c+o_L(1))\Gamma_*^2)$ by~\eqref{eq:lamantin-J-sums}. The squares cost $o_L(1)\Gamma_*^2$ by~\eqref{eq:lamantin-K-step}. Substitution of~\eqref{eq:lamantin-J-step} proves~\eqref{eq:lamantin-drift}.
\end{proof}

\paragraph{The contribution of each order of reflection.}
The lower bound for the product uses both orders of the pairs in~\eqref{eq:lamantin-drift}. To control each factor separately we shall need a lower bound with either order prescribed. At an entrance to wall $1$ the coefficient which changes is $S$, so its gain comes from \emph{earlier} visits to wall $2$. The roles of the walls are interchanged for $T$.

For $A=1,2$ and $i_0\leq j\leq m$ we set
\bel{eq:lamantin-ordered}
 \mathcal P_A(j)=
 \sum_{\substack{i_0\leq h<i<j\\ A_h=3-A,\ A_i=A}}
 (l_h-t_0)|u_h u_i|.
\ee
We claim that for each $A$ separately, with the same $\zeta$ frozen at $m$, we have
\bel{eq:lamantin-ordered-lower}
 \gamma_j^2\lesssim 1+\zeta\mathcal P_A(j),
 \qquad
 \zeta\sum_{\substack{i_0\leq i<m\\ A_i=A}}
 \frac{\mathcal P_A(i+1)-\mathcal P_A(i)}{H_i^2}
 \geq c_1\log\Gamma_*-C .
\ee
Here $\gamma_i=\Gamma_{D(i)}$ as above and $c_1>0$ is independent of the small constant in the count condition. The first comparison of~\eqref{eq:lamantin-ordered-lower} uses only the motion of the velocity and the position. It does not require the estimates for the logarithms.

\emph{Intervals with many reflections.}
Fix $j$ and truncate the masses $M_B$ of~\eqref{eq:lamantin-masses} just before $j$. For any dyadic interval containing a visit to wall $3$, the number of entrances is bounded by Step~{\bf 6} of Proposition~\ref{prop:three-block-entrances}. On every other interval the walls alternate. On any consecutive portion the difference of the two masses is bounded by a constant. Indeed $|u_i|$ is nonincreasing up to rapidly decreasing errors by the reflection law, and summation by parts against $\sqrt{\widetilde t_i}$ costs at most $C\sqrt B$ times the largest speed, hence a constant. When $M_B$ is large, split the interval where half its mass is first reached. Each single entrance contributes a bounded amount, so each wall contributes at least $M_B/8$ on each side for $M_B$ sufficiently large. Summing over all pairs with the earlier index on the left at wall $3-A$ and the later index on the right at wall $A$ controls $M_B^2$ by the contribution to $\mathcal P_A(j)$ in that interval, since $l_h-t_0\asymp B$. Thus
\be
 \mathcal V(D(j))\lesssim i_0^2+\log l_j+\mathcal P_A(j).
\ee

\emph{The cost of the other intervals.}
We show that the same order of the pairs controls the logarithm in this estimate. Write $a=3-A$ and use the two scalar velocities
\be
 U_1=\vbtot,\qquad U_2=\vbtot+\vb^1 .
\ee
Both are comparable to $\vbtot$ by causality. Each $U_a$ decreases by $|u_h|$ on a completed passage at its own wall and is unchanged at the other walls, up to rapidly decreasing errors. Within the passage the leading force has the same sign. Denote by $M_{a,B}$ the part of $M_B$ coming from wall $a$.

Set $F=\widetilde t_j$. For dyadic $D$ with $\widetilde t_{i_0}\leq D\leq\sqrt F$, we integrate $\del_t\vatot\lesssim U_a$ from $t_0$ to $D-2$, expressing $U_a$ backwards from $l_j$. Since $\vatot(D-2)\gtrsim\sqrt D$, we obtain
\bse
\be
 1\lesssim
 \sqrt{\widetilde t_{i_0}/D}\,\widetilde t_{i_0}^{\delta}
 +\sum_{B\leq F^{3/4}}\min(B/D,D/B)^{1/2}M_{a,B}.
\ee
Indeed a completed passage starting in $[B,2B)$ in the variable $2+t$ contributes at most $C\min(B,D)|u_h|$ before division by $\sqrt D$, since its exit time is $O(B)$ by the duration estimate in Proposition~\ref{prop:three-count-growth}. The first term covers the initial position and the earlier passages. The endpoint and the later passages cost at most $C\sqrt D(F^{3/4})^{-1/2+\delta}=o_L(1)$ by the velocity and count bounds. The discarded errors are summable. Squaring and summing in $D$, using the summable geometric kernel, gives
\be
 \log F\lesssim 1+\widetilde t_{i_0}^{2\delta}+\sum_{B\leq F^{3/4}}M_{a,B}^2 .
\ee
\ese
If the range is empty the first two terms suffice.

We now use $U_a\lesssim U_A$ at each entrance $h$ to wall $a$. Telescoping both velocities to $l_j$ gives
\be
 \sum_{\substack{h\leq i<j\\ A_i=a}}|u_i|
 \lesssim \sum_{\substack{h<i<j\\ A_i=A}}|u_i|+\vbtot(l_j)+O_N(\widetilde t_h^{-N}).
\ee
Multiply by $\widetilde t_h|u_h|$ and sum over these $h$ in the intervals $B\leq F^{3/4}$. The left-hand side includes at least half the square of each mass up to fixed factors, including its diagonal. The right-hand side uses only the prescribed order in~\eqref{eq:lamantin-ordered}. The endpoint costs $O(F^{-1/2+\delta}(F^{3/4})^{1/2+\delta})$. Here $\delta<1/100$ as in Step~{\bf 2} of~\autoref{prop:three-block-entrances}. Thus the endpoint costs $O(F^{-1/8+7\delta/4})$ and $\zeta\widetilde t_{i_0}^{2\delta}\lesssim L^{-1+32\delta}=o_L(1)$. This proves the first inequality of~\eqref{eq:lamantin-ordered-lower}, since $\zeta(i_0^2+\widetilde t_{i_0}^{2\delta})=o_L(1)$.

\emph{Division by the current product.}
By Proposition~\ref{prop:lamantin-drift} we have $H_i^2\lesssim\gamma_i^2\lesssim 1+\zeta\mathcal P_A(i)$. We divide the increment of $\zeta\mathcal P_A$ by this last upper bound and sum. The inequality $\log(1+x)\leq x$ for $x\geq0$ gives a lower bound by a fixed multiple of $\log(1+\zeta\mathcal P_A(m))$. The comparison at $j=m$ proves the second inequality of~\eqref{eq:lamantin-ordered-lower}.

\subsection{Separate estimates for the two logarithms}
In the logarithm of the ratio the same ordered pairs as in~\eqref{eq:lamantin-drift} occur with opposite signs. The next estimate compares the two orders even when the reflections belong to different alternations.

\begin{theorem}[Individual bounds at the free entrances]\label{thm:lamantin-separate}
In dimension $3$, consider a pointed rolling development in the billiard gauge on the balls of Section~\ref{subsec:three-quadratic}. Assume the initial data, logarithmic thickness, rolling margins and bootstrap estimates of Proposition~\ref{prop:lamantin-drift} through entrance $m$, including the count~\eqref{eq:three-local-count} or its directional version~\eqref{eq:three-direction-count}. Let $S=\vS_1{}^2$ and $T=\vT^1{}_{23}$ have initial moduli bounded above and separated from zero. There exists $0<\nu<1/2$ such that, for a sufficiently small count constant and then $L$ sufficiently large, one has at $(l_m,x_*)$ for $m\geq i_0$
\bel{eq:lamantin-margin}
 \Gamma_*^\nu\lesssim\min(|S|,|T|)
 \leq\max(|S|,|T|)\lesssim\Gamma_*^{1-\nu}.
\ee
For every $\eta>0$, decreasing the count constant if necessary and then taking $L$ sufficiently large, one also has
\bel{eq:lamantin-two-logs}
 \max_{Z=S,T}\Bigl|\log|Z|-\frac12\log\Gamma_*\Bigr|
 \leq C_\eta+\eta\log\Gamma_*+
 C_\eta\log\bigl(1+\zeta\log l_m\bigr).
\ee
Here $\Gamma_*$ is given by~\eqref{eq:lamantin-masses} for $m\geq i_0$. At the entrances before $i_0$ both moduli and their inverses are bounded. The constants are independent of the last entrance, which can be the entrance to an unfinished reflection.
\end{theorem}

\begin{proof}
\noindent{\bf 1.} \emph{The cost of changing the correction.}
The initial portion follows from Step~{\bf 3} of Proposition~\ref{prop:three-initial-jets}, since the logarithmic count through $i_0$ is bounded by a fixed power of $\log L$. Fix $m\geq i_0$ and use the same $X$ and $\zeta$ as in Proposition~\ref{prop:lamantin-drift}. In one dyadic interval there are at most a fixed number of visits to wall $3$. Indeed at such a visit $\vatot/\rho$ is bounded by the chamber inequalities. The short interval bound of Proposition~\ref{lem:weighted-entrances} then applies on a preceding interval of length comparable to $D$. Starting at the last such visit and going backwards proves the claim. One can use the completed exits for this count and add a single passage crossing the upper endpoint. Between these visits walls $1,2$ alternate. The incoming speeds satisfy $u_{i+1}-u_i=(\vb^1+\vb^2)(l_i)$ up to rapid errors. The right-hand side is nonnegative and preserved by both reflections, and its derivative is preserved to the same accuracy. Thus $|u_i|$ decreases and $\delta_i$ is affine up to rapid errors.

By the velocity estimate in Step~{\bf 1} of Proposition~\ref{prop:three-block-entrances}, on such an interval we have
\bse
\bel{eq:lamantin-small-b}
 |b_i|+|\delta_i|\lesssim\sqrt\zeta+D^{-1/4}
 \quad(A_i=1,2).
\ee
For $b_i$ we use the bounded dual norm of the first component since $\va^1/\rho$ is bounded in the chamber. This bound holds also at the end of the last step by~\eqref{eq:lamantin-compensate}. In addition, the estimates of Steps~{\bf 2} and~{\bf 3} of that proposition give
\bel{eq:lamantin-step-variation}
 \sum_{D(i)=D,\ i_0\leq i<m}
 \frac{|\Delta_i H|+|\Delta_i K|}{\Gamma_D}\lesssim c+o_L(1).
\ee
\ese
Indeed $|Xu_i|/\gamma_i$ and $|u_i X L_{A_i,i}|/\gamma_i$ are bounded by a constant times the cost $d_i$ of~\eqref{eq:three-speed-loss}, using the positive order one and the lower bound for $\omega_i$ in that proof. These costs have small sum on each interval. The remaining errors have a strictly negative power of $D$ times the logarithmic count.

The two corrections in Lemma~\ref{lem:lamantin-even} give an additional cancellation if we use $R^-$ throughout, even between alternations. At wall $2$ this is already the correction for the active wall. At wall $1$ the cost of using $R^-$ in place of $R^+$ is the change of $\log(1-b^2/H^2)$. Here $b_{i+1}=-b_i$ up to a rapidly decreasing error. Hence this cost is at most
\bel{eq:lamantin-cubic}
 C\frac{\zeta+D^{-1/2}}{\Gamma_D^2}
       \frac{|\Delta_i H|}{\Gamma_D}+O_N(D^{-N}),
 \qquad D=D(i).
\ee
Indeed $|H_i|,|H_{i+1}|\gtrsim\Gamma_D$ and $|b_i|/\Gamma_D=o_L(1)$. This extra factor $|\Delta_i H|/\Gamma_D$ is important on intervals containing few reflections. There is no cost for restarting the correction at the beginning of a dyadic interval.

The transfer errors remain rapidly decreasing in these logarithms since the protected coefficient has inverse bounded by a fixed power of $\ell_i$. At wall $3$ the change of $H$ is $O(\widetilde t_i^{-\alpha})$ by~\eqref{eq:lamantin-K-step} and the reflection invariance of $h$. The coefficient $T$ is protected and $b$ changes by a rapidly decreasing error. Thus the total change of $R^-$ at wall $3$ is $o_L(1)$.

\vskip.2cm
\noindent{\bf 2.} \emph{The contribution to each logarithm.}
Unless otherwise specified, sums over $i$ below are restricted to $i_0\leq i<m$ at walls $1,2$. By~\eqref{eq:lamantin-J-step} and~\eqref{eq:lamantin-J-sums}, grouping $\gamma_i$ between successive powers of two gives
\bse
\bel{eq:lamantin-errors-divided}
 \sum_i\frac{|\Delta_i K|}{\gamma_i}\lesssim 1+\log\Gamma_*,
 \qquad
 \sum_i\frac{|u_i|\,|\mathcal E_{A_i,i}|}{\gamma_i^2}
 \lesssim(c+o_L(1))(1+\log\Gamma_*).
\ee
The sum of~\eqref{eq:lamantin-cubic} is bounded by $C(c+o_L(1))(1+\log\Gamma_*)$. Indeed we first use~\eqref{eq:lamantin-step-variation}, then sum over the occupied intervals using~\eqref{eq:lamantin-count-use}, which gives
\be
 \sum_D\frac{\zeta}{\Gamma_D^2}
 \lesssim\sum_{D\leq D(m)}\frac{\zeta}{1+\zeta\log D}
 \lesssim 1+\log(1+\zeta\log l_m)\lesssim 1+\log\Gamma_* .
\ee
By the identity for $\Delta_i R^{\epsilon_i}$ in Lemma~\ref{lem:lamantin-even}, replacing its logarithm by $\epsilon_i\Delta_i K/H_i$ costs at most $o_L(1)|\Delta_i K|/\gamma_i$ in addition to the transfer errors. The correction at the two ends of the full history is bounded. Using~\eqref{eq:lamantin-K-step} and~\eqref{eq:lamantin-J-step} we obtain
\bel{eq:lamantin-ratio-pairs}
 R_m-R_{i_0}
 =\frac{\zeta}{4}\sum_i\epsilon_i
     \frac{\mathcal P_{A_i}(i+1)-\mathcal P_{A_i}(i)}{H_i^2}
   +\mathcal B,\qquad
 |\mathcal B|\leq C+C(c+o_L(1))\log\Gamma_* .
\ee
The same formula with all signs positive holds for the change of $\log|H|$, with another error satisfying the same bound. In fact we use $\log|K|$ at the two endpoints and expand each increment. Replacing $1/K_i$ by $1/H_i$ costs $O((c+o_L(1))/\gamma_i)$ by~\eqref{eq:lamantin-count-use}. The quadratic remainders are summable with the stated bound by~\eqref{eq:lamantin-errors-divided} and~\eqref{eq:lamantin-K-step}.

Since $\sigma+\tau=\log|4H|$ and $\sigma-\tau=R$, addition and subtraction separate the two orders. With $Z_1=S$ and $Z_2=T$ denoting the factor that changes at the indicated wall, we have
\bel{eq:lamantin-individual-gain}
 \log|Z_A(l_m,x_*)|=
 \frac{\zeta}{4}\sum_{\substack{i_0\leq i<m\\ A_i=A}}
 \frac{\mathcal P_A(i+1)-\mathcal P_A(i)}{H_i^2}
 +O\bigl(1+(c+o_L(1))\log\Gamma_*\bigr).
\ee
\ese
Both sums are nonnegative. By~\eqref{eq:lamantin-ordered-lower}, first choosing $c$ small and then $L$ large gives the lower bound in~\eqref{eq:lamantin-margin} with a fixed $\nu>0$. The upper bound follows from $|ST|\asymp\Gamma_*$. This argument includes $\zeta=0$, when both leading sums vanish.

\vskip.2cm
\noindent{\bf 3.} \emph{Pairs on different alternations.}
Let $P_{A,i}=\sum_{i_0\leq h<i,\,A_h=A}(l_h-t_0)|u_h|$, $P_i'=P_{1,i}+P_{2,i}$, and put $M_D'=\sum_{B\leq D}(B/D)^{1/2}M_B$. For $D(i)=D$ we claim
\bse
\bel{eq:lamantin-pair-discrepancy}
 |P_{1,i}-P_{2,i}|\lesssim\sqrt D,\qquad
 0\leq P_i'\lesssim\sqrt D\, M_D' .
\ee
On each preceding alternating string with $B\leq 2+l_h<2B$ the alternating partial sums of $|u_h|$ cost at most $C/\sqrt B$ by monotonicity up to rapid errors. Since $l_h-t_0$ increases and is at most $2B$, summation by parts gives $C\sqrt B$ for the weighted difference. This estimate includes truncated strings at either endpoint. There are boundedly many strings per interval, and $\sum_{B\leq D}\sqrt B\lesssim\sqrt D$. The second bound follows by taking absolute values.

In~\eqref{eq:lamantin-ratio-pairs} replace $P_{3-A_i,i}$ by $P_i'/2$. By~\eqref{eq:lamantin-pair-discrepancy} the cost on this interval is at most $C\zeta M_D/\Gamma_D^2$. For the common term the partial sums of $\epsilon_i|u_i|$ on each string cost at most $C/\sqrt D$. The nondecreasing function $P_i'$ has supremum and total variation at most $C\sqrt D\,M_D'$, while $H_i^{-2}$ has supremum and total variation at most $C/\Gamma_D^2$ by~\eqref{eq:lamantin-step-variation}. A second summation by parts gives
\bel{eq:lamantin-pair-gain}
 \zeta\Bigl|\sum_{i:\,D(i)=D}
 \epsilon_i\frac{|u_i|P_{3-A_i,i}}{H_i^2}\Bigr|
 \lesssim \frac{\zeta M_D'}{\Gamma_D^2}.
\ee
\ese
The right-hand side contains only one power of the accumulated speeds. The positive sum for the squared product in~\eqref{eq:lamantin-drift} contains two.

\vskip.2cm
\noindent{\bf 4.} \emph{The two logarithms.}
Since $\Gamma_D$ is nondecreasing and the geometric kernel is summable, $\sum_D\zeta M_D'/\Gamma_D^2\lesssim\sum_D\zeta M_D/\Gamma_D^2$. For each $\lambda>0$, the inequality $x\leq\lambda x^2+1/(4\lambda)$ and~\eqref{eq:lamantin-mass-sum} give
\be
 \sum_D\frac{\zeta M_D}{\Gamma_D^2}
 \lesssim\lambda(1+\log\Gamma_*)+
 C_\lambda\sum_D\frac{\zeta}{\Gamma_D^2},\qquad
 \sum_D\frac{\zeta}{\Gamma_D^2}\lesssim\log(1+\zeta\log l_m).
\ee
The last comparison follows by summing $\zeta/(1+\zeta\log D)$ over powers of two using~\eqref{eq:lamantin-count-use}. It holds also for $\zeta=0$. Choose $\lambda$, then $c$ small and $L$ large. Since $\sigma_m+\tau_m=\log|4H_m|=\log\Gamma_*+O(1)$ and $\sigma_m-\tau_m=R_m$, the estimate for $R_m$ proves~\eqref{eq:lamantin-two-logs}.
\end{proof}

\paragraph{The radius available during one alternation.}
We give a quantitative application of Proposition~\ref{prop:lamantin-log-radius}. It checks the earlier radii at which the sources are used. We return to local indices $1,\ldots,m$ for a single alternation, with the frozen field of the full history. Use the same $\zeta$ as for that history.

\begin{corollary}[Radius on an interval of comparable times]\label{cor:lamantin-spend}
Take $D\leq 2+l_i<2D$, $m\geq2$ and $p_1\leq C(\log D)^{1+\beta/2}$. Let $V=\max_i|u_i(x_*)|>0$, $\omega=\sqrt\zeta+D^{-\alpha}$ with $\alpha>0$, and choose $B\geq p_1+4m$ in~\eqref{eq:lamantin-log-weights}. At the initial radius $\mathcal R_2=\rho_* V/\omega$, with $\rho_*>0$ sufficiently small, suppose the following bounds hold with fixed constants.
\begin{itemize}
\item The speeds satisfy $\|u_i\|_{\mathcal R_2,p_1}\lesssim V$. Their jets are affine in $i$ up to errors whose full norms sum to at most $CV$.
\item With $a$ as in Proposition~\ref{prop:lamantin-log-radius} one has
\be
 N_2(\mathcal R_2)/a+Z_2(\mathcal R_2)\lesssim\rho_*,\quad
 |\mathfrak e_i|_{\mathcal R_2,p_i-1,+}+|\phi_i|_{\mathcal R_2,p_i-1,+}\lesssim\rho_*\omega,\quad
 |\phi_i(x_*)|\lesssim\omega
 \quad(1\leq i<m).
\ee
\end{itemize}
If $m\omega/a\leq c_2\rho_*$ with $c_2$ sufficiently small, then at every entrance $2\leq i\leq m$ one has
\bel{eq:lamantin-whole-block}
 N_i(\mathcal R_2/2)/a+Z_i(\mathcal R_2/2)\lesssim\rho_*
\ee
through order $p_i$, independently of the length of the alternation.
\end{corollary}

\begin{proof}
\noindent{\bf 1.} \emph{The signed speeds.}
In an affine progression each complete pair in $V_{bi}$ is minus the common difference. The number of pairs times the norm of that difference is bounded by the sum of the norms at the two ends of the progression. An unpaired term is a convex combination of those ends. This argument applies separately to every ordered derivative before taking the maximum over $b$. Adding the sum of the error norms gives
\be
 \|(V_{bi})_{i<b\leq m}\|_{\mathcal R_2,p_1}\lesssim V .
\ee
This is the cancellation of~\eqref{eq:st-log-ratio-total} at the largest radius used on the interval. Small values of one or more individual speeds do not affect it.

\vskip.2cm
\noindent{\bf 2.} \emph{Absolute decrease of the radius.}
Take $\mathcal R_{i+1}=(1-1/B)\mathcal R_i-M'V/a$ with $M'$ a sufficiently large fixed constant. The sum of the decreases is at most $m\mathcal R_2/B+M'mV/a\leq\mathcal R_2/2$ for small $c_2$. This gives both tests in~\eqref{eq:lamantin-log-radius}. Up to a possible first failure, iteration of~\eqref{eq:lamantin-log-product-bound} gives
\be
 N_i(\mathcal R_i)/a
 \lesssim \rho_*+m\rho_*\omega/a
 \lesssim\rho_* .
\ee
Consequently the sum of the additive terms in~\eqref{eq:lamantin-log-individual-bound} is at most $Cm\rho_*\omega/a$. For sufficiently small $\rho_*$ this proves both smallness conditions by induction, including the condition on each source, and gives~\eqref{eq:lamantin-whole-block} by restriction.
\end{proof}

\paragraph{Verification in the range of the count estimate.}
On an alternation as in Lemma~\ref{lem:three-speed-ratios} lying in one dyadic interval after $i_0$, take the hypotheses of Theorem~\ref{thm:lamantin-separate}. We check the preceding corollary for the solution using the estimates already available in this range. Here $V$ is the largest normal speed on this alternation. We take $a$ a sufficiently small fixed multiple of $\Gamma_D$ by Proposition~\ref{prop:lamantin-drift} and protection of the preceding coefficient. Use $X,D^{-2\kappa}\ehat_l$ as the fixed fields with $\kappa$ from~\eqref{eq:three-speed-loss}. Choose $\alpha$ positive and sufficiently small compared with $\kappa$ and the decay exponents of the errors in Steps~{\bf 3} and~{\bf 4} of Proposition~\ref{prop:three-block-entrances}.

\begin{itemize}
\item \emph{Velocity.} The affine recurrence for the derivatives follows by differentiating the reflection at fixed times, since $\vb^1+\vb^2$ is preserved. The errors through $p_1$ are rapidly decreasing by the weighted transfer estimates of Part~II. The losses from summing twice over the alternation and dividing by $V$ are polynomial by~\eqref{eq:three-log-speed}. At radius $r=\mathcal R_2\lesssim \rho_*D^{-1/2+\alpha}$ we have
\be
 |Xu_i|_{r,p_1,+}
 \lesssim r\bigl(\zeta D V+D^{1/6}+D^{-2\kappa}\sqrt D/L\bigr)
            +r^2\sqrt D/L
 \lesssim \rho_*\omega .
\ee
Indeed the second derivative in $X$ uses the angular projection in Step~{\bf 1} of Proposition~\ref{prop:three-block-entrances}, the mixed derivative uses the scaled fixed field, and the higher orders use the third derivative bound in Step~{\bf 1} of Proposition~\ref{prop:three-initial-jets}. The same mixed bound applies to the positive orders of a scaled transverse derivative. Since $|Xu_i(x_*)|\lesssim\omega$, the first shift gives $|u_i|_{r,p_1,+}\lesssim r\omega=\rho_*V$.
\item \emph{Logarithms and changes of frame.} The radii $\omega_i\chi_i/\sqrt{\widetilde t_i}$ of~\eqref{eq:three-speed-loss} dominate $\mathcal R_2$ by a factor at least $c'/\rho_*$ since $\chi_i^{-1}\lesssim\sqrt\zeta+D^{-\kappa/2}$ and $\omega_i$ is bounded below there. The transverse fields are smaller up to a fixed factor. Through $p_1$ the factorial weights in both calculations are $1/k!$ apart from the radius. Passing to sums over ordered derivatives costs at most a fixed factor per order, absorbed by restriction. Thus the positive orders at the start cost $O(\rho_*)$ for the logarithms and $O(\rho_*a)$ for the products, using the bound for $H$ and expanding the exponential. At the first entrance of this application both coefficients are controlled by Part~II. In the general test $\widetilde H_1$ may vanish.
\item \emph{Size of the sources.} The terms in $\phi_i-Xu_i$ consist of the changes of frame, the algebraic terms and the transfer errors. In the restricted norms they cost a negative power of $D$ by Steps~{\bf 3} and~{\bf 4} of Proposition~\ref{prop:three-block-entrances}. Indeed the frame difference costs $O(D^{-1/12})$ before undoing the transverse scaling, and the extra derivative on the logarithm at half the available radius is multiplied by $u_i$. The algebraic changes are $O(\ell_i \widetilde t_i^{1/16-1/2})$ before multiplication by the other factor, which costs at most powers of $\ell_i$ by~\eqref{eq:three-zero-target}. Choosing $\alpha$ small makes these errors $o(\omega)$ for fixed $\rho_*$. In particular $|\phi_i(x_*)|\lesssim\omega$. Finally $m\omega/a\lesssim c+o_L(1)$ by~\eqref{eq:lamantin-count-use} and the logarithmic count. We choose $c$ after $\rho_*$.
\item \emph{The initial list.} It remains to check $N_2$ at $\mathcal R_2$. In~\eqref{eq:lamantin-log-pair} the sum of the positive orders of $Xu_i$ costs at most $Cm\rho_*\omega$. By restriction from the larger radius at entry, $\mathcal R_2\|XG_1\|_{\mathcal R_2,p_2}\lesssim\rho_*$. The term with $V_{b1}$ therefore costs at most $CV\rho_*/\mathcal R_2=C\omega$ in the norm of the list. Together with the estimates for $\widetilde H_1$ and $\mathfrak e_1$ this gives $N_2(\mathcal R_2)\lesssim\rho_*a$. Only the first active logarithm enters this initial list.
\end{itemize}

\filbreak
\paragraph{The last entrance and the first coefficient test.}
We spell out the consequence for the original logarithmic lower bound. It uses no information about the probability distribution of a terminal product.

\begin{corollary}[Persistence of the wall coefficients up to the first failure of the count]\label{cor:lamantin-first}
Let $n=3$, $\beta>0$ and $2/3<\vartheta<1$. Use the assumptions of Theorem~\ref{thm:lamantin-separate} up to a putative first contact with the central margin~\eqref{eq:rolling-strengthened}, with $e^{-\hstop(t)}=1/(1+\log(2+t))$. Assume the single-wall and free estimates of Section~\ref{subsec:three-quadratic} through observation. Suppose that $C_3$ satisfies the hypotheses of Proposition~\ref{prop:wall-variation-before-stop} with a fixed positive initial margin. Then one can exclude a first loss of the coefficient condition on the reference line labelled $x_*$ as long as the chosen count condition holds. At all free observations, including switching endpoints, one has
\bel{eq:lamantin-contact-time}
 \min_{1\leq A\leq 3}|C_A(t,x_*)|\geq c_0'>0
\ee
with $c_0'$ independent of the observation time. For $0<\beta<1$ the count condition is automatic. For every fixed $\beta>0$ it holds at least for $\log t\leq c'\xi_L^{-2/\beta}$, with $\xi_L$ as in~\eqref{eq:three-effective-size}.
\end{corollary}

\begin{proof}
\noindent{\bf 1.} \emph{The entrance values.}
Take each entrance reached so far as the last one in Theorem~\ref{thm:lamantin-separate}. Since $\Gamma_*\geq1$, the lower bound in~\eqref{eq:lamantin-margin} gives a fixed positive margin for $|C_2|=|S|/2$ and $|C_1|=|T|/2$, also when the incoming wall is $3$. The earlier entrances have the same property by the initial estimate of the theorem. On every passage at wall $1$ or $2$ the incoming active coefficient is protected up to rapidly decreasing errors. Thus the active lower bounds needed for Proposition~\ref{prop:wall-variation-before-stop} hold through the first contact, giving a fixed positive margin for $|C_3|$ throughout. This use of protection requires no estimate for the inactive coefficient inside a passage. The two ranges for the count follow from Proposition~\ref{prop:three-block-entrances}.

\vskip.2cm
\noindent{\bf 2.} \emph{The part after the last entrance.}
Consider a completed passage with index $m\geq i_0$ and use the incoming estimates at $l_m$. At walls $1,2$ the product change through that exit is bounded by
\be
 C\bigl(|Xu_m|+|u_m XG_m|+\widetilde t_m^{-\alpha}\bigr)
 \lesssim L^{-1/2}+\widetilde t_m^{-\alpha'}
\ee
for some $\alpha'>0$, using the field frozen at that entrance,~\eqref{eq:lamantin-small-b} and the order-one bound in~\eqref{eq:lamantin-K-step}. Here $G_m$ is the logarithm of the incoming active coefficient. The product at entry is separated from zero. Protection of the active factor therefore preserves the lower bound for the other factor up to a multiplier $1+o_L(1)$. At wall $3$ the change of $S$ is $-I\vS_1{}^3$ up to rapid errors and is $o_L(1)$ by the incoming margin and~\eqref{eq:three-zero-target}. For the initial portion the order-zero induction in Step~{\bf 3} of Proposition~\ref{prop:three-initial-jets} applies through each completed exit, since the transfer there precedes the free integration. Free evolution has rapidly decreasing total cost from the preceding exit and the threshold decreases.

Inside a passage, including a final unfinished passage, the active height stays below $2\hsub/3\leq\vartheta\fsub(\vatot)$ by the switching levels and compression. The active coefficient is protected up to rapid errors at walls $1,2$ and has the assumed margin at wall $3$. Thus the first alternative of~\eqref{eq:rolling-strengthened} suffices there. No lower bound for an inactive coefficient inside the last passage was used.
\end{proof}

\paragraph{Scope of the comparison.}
The two ordered sums in~\eqref{eq:lamantin-individual-gain} exclude loss of either coefficient for arbitrarily late observations under the count condition. The proof uses neither a terminal density for the corrected product nor the weighted moment~\eqref{eq:lamantin-moment}. The estimate for the radii uses the bounds of Part~II. To apply the result in probability, we will express the count by integrals of the actual forces in Section~\ref{subsec:lamantin-count-law} below.

\subsection{Angular concentration up to the first large number of returns}
\label{subsec:lamantin-count-law}

\paragraph{Counting reflections by integrating the normal force.}
We return to the Einstein evolution with the standard wall rate $e^{-\hstop(t)}=(1+\log(2+t))^{-1}$. In this subsection $n=3$ and the ridge thickness in~\eqref{eq:single-ridge-law} is logarithmic with $\beta>2$. We use the cutoff~\eqref{eq:smaller-frozen-order} and the parameters of Section~\ref{subsec:three-quadratic}. The estimates for the two logarithms exclude a first loss of a coefficient while the count condition holds. To compare nearby solutions up to this time, we need a continuous test. The number of entrances in a fixed time interval can jump when an entrance crosses either endpoint.

On the reference line labelled $x_*$ let $z_A=w_A\cdot\va$, $v_A=w_A\cdot\vb$ and $\mu_A^2=v_A^2+4C_A^2e^{-2z_A}$. Use the smooth cutoff $\chi$ in~\eqref{eq:unfolded-cutoff} and set
\be
 f_A=2\chi(z_A/\hsub) C_A^2 e^{-2z_A}.
\ee
We set $f_A/\mu_A=0$ off the support of the cutoff. On its support a single passage is active, and $\mu_A$ has an inverse polynomial lower bound by the incoming speed estimate~\eqref{eq:three-log-speed} and the normal equation. For each dyadic time scale $B\geq1$ let $I_B(t)=\{v\in[t_0,t]:B\leq 2+v<2B\}$. Define
\bel{eq:lamantin-integrals}
 \begin{aligned}
 N_B(t)&=\int_{I_B(t)}\sum_{A=1}^3\frac{f_A(v)}{\mu_A(v)}\,dv,\qquad
 M_B^{\rm int}(t)=\int_{I_B(t)}\sqrt{2+v}\,(f_1(v)+f_2(v))\,dv,\\
 \mathcal V^{\rm int}(B,t)&=\sum_{B'<B}M_{B'}^{\rm int}(t)^2 .
 \end{aligned}
\ee
Here and below the sums over time scales are dyadic. For a fixed number $B_L\geq L$ we use the continuous function
\bel{eq:lamantin-stop-count}
 \mathcal N(t)=\max_B\frac{N_B(t)}{\sqrt{B_L^2+\mathcal V^{\rm int}(B,t)}} .
\ee
Only finitely many intervals enter on a finite slab. Each denominator is fixed before the corresponding numerator starts increasing.

\begin{lemma}[Comparison with the numbers of entrances]\label{lem:lamantin-continuous}
On a regular bootstrap interval as in Section~\ref{subsec:three-quadratic}, let $n_B$ and $\mathcal V(B)$ be the count and the sum of squared masses of Proposition~\ref{prop:three-block-entrances}, stopped at $t$. For $B\leq 2+t$ one has
\bel{eq:lamantin-count-compare}
 |N_B(t)-n_B|\lesssim1,\qquad
 B_L^2+\mathcal V^{\rm int}(B,t)\asymp B_L^2+\mathcal V(B) .
\ee
If $\sqrt{\zeta_i}\leq C_*/B_L$ at the entrances, with $\zeta_i$ as in~\eqref{eq:three-direction-count}, one has
\bel{eq:lamantin-count-implies}
 \max_{l_i\leq t}
 \frac{n_{D(i)}(l_i)\sqrt{\zeta_i}}{\sqrt{1+\zeta_i\mathcal V(D(i))}}
 \lesssim_{C_*} B_L^{-1}+\mathcal N(t).
\ee
\end{lemma}

\begin{proof}
On a completed passage from $l_i$ to $r_i$ the normal equation gives $\del_t v_A=4C_A^2e^{-2z_A}$ up to a rapidly decreasing error. The omitted part of this force is supported at $z_A\geq\hsub/5$ and has rapidly decreasing integral. The amplitude $\mu_A$ equals $|u_i(x_*)|$ up to the same accuracy, and the two endpoint speeds have opposite signs by Corollary~\ref{cor:uniform-entry} and the exit condition. Thus for every fixed $p>0$ we obtain
\be
 \int_{l_i}^{r_i}\frac{f_A}{\mu_A}\,dv=1+O_p(\widetilde t_i^{-p}),\qquad
 \int_{l_i}^{r_i} f_A\,dv=|u_i(x_*)|+O_p(\widetilde t_i^{-p}).
\ee
On a partial passage the integrals are bounded above by the same respective main terms up to rapid errors. This follows by integrating only to the observation and using $|v_A|\leq\mu_A$. All complete passages are reflected in this regime. At most one passage crosses each endpoint. The errors sum by Corollary~\ref{cor:logarithmic-bounce-count}, proving the count estimate.

Put $s_B=\sum_{i\in\mathcal J_B}\widetilde u_i$ in the notation of Proposition~\ref{prop:three-block-entrances}. The duration estimate in Proposition~\ref{prop:three-count-growth} gives $2+r_i\leq(1+o_L(1))\widetilde t_i$ on every completed passage. Consequently its weighted integral, if $A_i=1,2$, is comparable to $\widetilde u_i$ and meets at most two successive intervals. On a partial passage the same upper estimate follows from the bound on duration up to observation. Indeed the height stays $O((2+v)^{1/6})$ and the integral of $\mu_A-|v_A|$ is bounded by the normal equation. Splitting at the turn gives $(v-l_i)|u_i|\lesssim(2+v)^{1/6}$, hence $2+v=(1+o_L(1))\widetilde t_i$ by~\eqref{eq:three-log-speed}.

For $B'\!<B$ we thus have $M_{B'}^{\rm int}\lesssim s_{B'/2}+s_{B'}$ up to summable errors. Conversely, if $2B'<B$, the two full intervals $B',2B'$ contain the contributions of all entrances at $B'$, giving $s_{B'}\lesssim M_{B'}^{\rm int}+M_{2B'}^{\rm int}$ up to the same errors. For $B'=B/2$ at most one passage is cut at $B$, and its normalized speed is bounded. Squaring and summing proves~\eqref{eq:lamantin-count-compare}. Finally the function $x/\sqrt{1+Vx^2}$ is increasing for $x\geq0$. Apply the comparison at $t=l_i$ with $x=C_*/B_L$ and use monotonicity of $\mathcal N$ to obtain~\eqref{eq:lamantin-count-implies}.
\end{proof}

\paragraph{The angular parameter and the spatial derivative.}
For the family of Proposition~\ref{prop:elephant-two-parameters} we take $B_L=L$. We give a second choice that separates the size of the spatial derivative of the direction from the size of its parameter derivative. This distinction permits a longer interval of observation. Neither choice imposes a symmetry on the projected data.

\begin{proposition}[Preparation of the direction at entry]\label{prop:lamantin-direction}
For some $\sigma_0>0$ and $L$ sufficiently large, one can take any
\bel{eq:lamantin-preparation}
 L\leq B_L\leq \exp(\sigma_0 L^{1/3})
\ee
and construct a mixture as in Proposition~\ref{prop:elephant-joint-law}, with the same uniform angular and longitudinal density bound. In the initial transverse comparison~\eqref{eq:three-transverse-start} one replaces $L^{-2}$ by $B_L^{-2}$. The initial norms, height and coefficient margins in Section~\ref{subsec:three-quadratic} remain uniform. At every entrance reached on the bootstrap interval one has $\sqrt{\zeta_i}\asymp B_L^{-1}$. All these estimates hold also along the piecewise differentiable paths joining nearby angular parameters in the proof below.
\end{proposition}

\begin{proof}
\noindent{\bf 1.} \emph{The two parameter derivatives.}
In~\eqref{eq:elephant-seed} use $p_\theta(u)=p(\theta+Lu/B_L)$. The constraint computation~\eqref{eq:elephant-momentum}--\eqref{eq:elephant-small-root} is unchanged, with the new spatial derivative. The complex neighborhoods there are uniform since $L/B_L\leq1$. We have
\be
 \partial_\theta p_\theta=p'(\theta+Lu/B_L),\qquad
 \partial_u p_\theta=(L/B_L)\partial_\theta p_\theta .
\ee
Thus $G(\ve_3\vb,\ve_3\vb)=m^2(L/B_L)^2|\partial_\theta p_\theta|^2+O(e^{-L})\asymp B_L^{-2}$. The term $\eta m p_\theta$ is null and orthogonal to the derivative of the arc. In~\eqref{eq:elephant-longitudinal} the derivative with respect to $\eta$ is still $1+O(L^2e^{-L})$. The initial angular derivative stays uniformly separated from zero. These statements also hold for $B_L=L$.

We apply the projection and finite Fourier approximation in Proposition~\ref{prop:elephant-joint-law} at fixed $L,B_L$, requiring errors small compared with $B_L^{-2}$ in the initial pairings. We use a rectangular grid and restrict each parameter interval to its middle half, keeping the original mixture weights. For each chart we fix its own restricted noise, independently of the continuous parameters. The density of the parameters increases by at most four. The approximation may be made in $C^1$ with values in the initial Gevrey norm at radius $R_0/2$. Indeed the uniform Fourier decay at order $s_{\rm seed}$ on a smaller chart and the bounded second differential in the weaker Sobolev topology give the decay of the differential by the difference quotient argument in Step~{\bf 1} of Proposition~\ref{prop:angular-increment-comparison}. This argument uses only the projection on the initial domain and $s_{\rm seed}<s$.

At fixed $\eta$ and fixed noises we require angular errors smaller than a sufficiently small multiple of the grid size and the differential errors smaller than half the lower bound on the angular derivative. The initial angular separation is then at least a fixed multiple of $|\theta-\widetilde\theta|$, including across grid cells. Within one cell use the projected parameter segment. Between cells use the two projected segments back to the exact data and the exact intervening arc. By shrinking the noise events and improving the approximation we can bound the length of each end segment by the grid size in the initial norm and preserve all initial margins along it. Since the exact family has uniformly bounded parameter derivative and the distance between different middle intervals is at least half the grid size, the total length is $O(|\theta-\widetilde\theta|)$.

\vskip.2cm
\noindent{\bf 2.} \emph{Transport of the pairings.}
Take fixed reference fields $\ehat_k,\ehat_l$. At free times their velocity derivatives follow the same reflection matrix across a completed passage, with error $O(\exp(-c\widetilde t_i^{1/6}))$. To see the exponent, differentiate at fixed endpoints the identity for the change of $v_A^2+4C_A^2e^{-2z_A}$ and the tangential velocity equation. Each remainder contains an inactive force or $\del_t C_A$ or its spatial derivative. These terms have the exponential factor from~\eqref{eq:common-switching} and the inactive wall estimates. At both ends the potential and its first derivative have this factor as well. Division by the difference of the two normal speeds costs a polynomial by~\eqref{eq:three-log-speed}. The duration and fixed spatial derivatives also cost polynomials. On free intervals the same exponential bound follows by integration on dyadic intervals.

Each reflection preserves $G$. In the pairing of the derivatives the errors are multiplied only by their polynomial bounds at that passage. Thus summing first within each dyadic interval and then from $2+t_0\asymp L^2$ onwards gives
\be
 \big|G(\ehat_k\vb,\ehat_l\vb)(l_i,x_*)
       -G(\ehat_k\vb,\ehat_l\vb)(t_0,x_*)\big|
 \lesssim e^{-c' L^{1/3}} .
\ee
No derivative of the entrance time occurs. At $l_i$ take the linear combination with the bounded components of $E_i=\ve_3(l_i,x_*)$. The constraint and its first derivative there give $\Omega_{E_i}^2=2G(E_i\vb,E_i\vb)+O(e^{-c''\widetilde t_i^{1/6}})$ as in the proof of Corollary~\ref{cor:three-direction-count}. The change of the components of $E_i$ from their initial values is $o_L(1)$ uniformly in $i$. Indeed the argument in Step~{\bf 1} of Corollary~\ref{cor:three-direction-count} bounds the change by the sum of the incoming speeds times $C\ell_j$ over earlier passages, up to rapidly decreasing errors. This sum is $o_L(1)$ by the logarithmic count and the speed bound. At the initial time all entries of the matrix of pairings are $O(B_L^{-2})$, and its value on the initial third field is bounded below by $c B_L^{-2}$. Replacing that field by the frozen $E_i$ therefore costs $o_L(1) B_L^{-2}$. Since $Y\asymp1$, choosing $\sigma_0$ sufficiently small makes the transport errors $o_L(1) B_L^{-2}$ as well and proves both bounds for $\sqrt{\zeta_i}$. The fixed lower cutoff $L^{-1}$ in~\eqref{eq:three-effective-size} has not been changed. We use the directional test~\eqref{eq:three-direction-count}.
\end{proof}

\paragraph{The two stopping conditions.}
Use the doubled balls with radii $2r(t)$ in~\eqref{eq:elephant-radius} and the law of Proposition~\ref{prop:lamantin-direction}. At the center let
\be
 m(\va)=\tfrac12\min_{A\ne B}(w_A+w_B)\cdot\va .
\ee
Choose a sufficiently small fixed $\epsilon>0$. We stop at the first contact with either of the levels
\bel{eq:lamantin-stops}
 m(\va)=2\fsub(\vatot),\qquad \mathcal N(t)=\epsilon .
\ee
We denote the first stopping time by $t_*$, allowing $t_*=\infty$. At a tie both estimates below apply. On a radial interval $D\leq d=\rho<2D$, $D=2^jcL$, we use the corrected direction $\omega_D$ of Proposition~\ref{prop:unfolded-cap} at the first radius reached, with $P=P_y$ fixed before projection. For $D=cL$ we take the initial direction. We choose $c$ so that all initial radii are in this first interval, decreasing the fixed ball of centers if necessary.

\begin{proposition}[Angular concentration for the stopped Einstein evolution]\label{prop:lamantin-concentration}
Let $n=3$, $1<s_{\rm seed}<s<2$ and $\beta>2$. Take the data in Proposition~\ref{prop:lamantin-direction}, the logarithmic rates and the two levels in~\eqref{eq:lamantin-stops}. In the billiard-time gauge on the prescribed doubled balls one has regular pointed developments up to and including every finite observation before or at $t_*$. For each center $y$ in the fixed compact ball, every angular arc $I$ and every radial interval one has
\bel{eq:lamantin-arc}
 \mathbb P\bigl(\text{the interval is reached by }t_*,\ \omega_D\in I\mid y\bigr)
 \leq C |I| .
\ee
The constant is uniform in $L,B_L,D$ and $y$. The probability uses the initial mass of the paths reaching the interval.
\end{proposition}

\begin{proof}
\noindent{\bf 1.} \emph{Continuation up to either level.}
For the comparison paths we also allow the weaker levels $3\fsub/2$ and $2\epsilon$. Choose $\epsilon$ so small that~\eqref{eq:lamantin-count-implies} and Proposition~\ref{prop:lamantin-direction} give the directional count with a strict margin for both choices of levels, taking $L$ large afterwards. The transport of the pairings and the comparison of the integrals use only the estimates on a bootstrap interval. In particular we have obtained the count before using Theorem~\ref{thm:lamantin-separate}.

We check continuation at a possible first loss of a bootstrap inequality. We take the enlarged frame bound of Section~\ref{subsec:elephant-centers}. The radius is positive on finite slabs and $-(2r)'=6\ell$ exceeds the bootstrap speed $2\ell$. The spatial oscillations of the wall heights and coefficients on such a ball are $O(\exp(-c_1(2+t)^{1/6}))$ by the polynomial derivative bounds and the radius. Thus even the weaker central ridge level improves the level $5\fsub/4$ on the balls. The normalized position bound follows from Lemma~\ref{lem:position-growth}. The compression estimates of Proposition~\ref{prop:strict-compression} apply with the switching levels~\eqref{eq:common-switching}. The bound $e^{\hstop}\vbtot=o_L(1)$ and~\eqref{eq:wall-height-sufficient} exclude a first zero of a height.

While the coefficient alternative holds, the active margin at entry follows from ridge separation. The logarithmic count of Corollary~\ref{cor:logarithmic-bounce-count} and the free amplitude~\eqref{eq:three-zero-target} give the polylogarithmic entrance bound of Proposition~\ref{prop:wall-variation-before-stop}. Its other hypotheses are the radial, separation, squeezing and single-wall estimates on the bootstrap interval. Corollary~\ref{cor:lamantin-first} now improves the coefficient condition on the reference line. At free times all three moduli have a fixed lower bound. Inside a passage only the active one is needed and the height is at most $2\hsub/3$. The spatial oscillation transfers these strict margins to the ball with $\vartheta=4/5$.

By Proposition~\ref{prop:three-block-entrances} and Corollary~\ref{cor:three-direction-count}, the pointwise, energy and frame estimates improve through the current observation, including the trace at an increase of the cutoff. For the frame bound one can also use its small total variation in Proposition~\ref{prop:wall-variation-before-stop}. The speed bounds at a reached entrance are conclusions of these estimates. No future entrance is tested. At any finite endpoint the bounds through order two give the finite geometric test~\eqref{eq:finite-geometric-test} by reconstruction on that finite interval. Theorem~\ref{prop:two-restart} therefore gives continuation unless a chosen level is reached, and regular traces at the level itself.

\vskip.2cm
\noindent{\bf 2.} \emph{Variation of the stopping tests.}
We apply Lemma~\ref{lem:elephant-buffer} with the paths of Proposition~\ref{prop:lamantin-direction}. On every regular slab up to the weaker levels, the fixed-time derivatives of the fields through any fixed spatial order, per unit length of initial variation, cost at most $\exp(CD^{2\delta}\log D)$ up to radius $2D$ by Proposition~\ref{prop:three-uniform-variation}. The path derivative is the constrained linearized solution by differentiability on finite regular slabs, as in Step~{\bf 2} of Proposition~\ref{prop:angular-increment-comparison}. On the support of each integrand in~\eqref{eq:lamantin-integrals}, division by $\mu_A$ costs only powers of $D$. At its boundary the cutoff is smooth and vanishes to all orders. We differentiate the integrands on fixed time intervals without differentiating any wall label. Integration costs at most $CD^2$ and the number of intervals is $O(\log D)$. The function $N/\sqrt{B_L^2+V}$ for $V\geq0$ has partial derivatives bounded by $1+|N|$ since $B_L\geq1$. In particular no positive power of $B_L$ enters this estimate.

For the moving upper endpoint the integrals are Lipschitz in time, including at a dyadic boundary. At equal interpolated radii we use the derivative of the hitting time following~\eqref{eq:elephant-gap}, with $2Y$ bounded below. Both weaker gaps therefore have Lipschitz bound $CD^p\exp(CD^{2\delta}\log D)$ for a fixed $p$. On a stronger history the gaps are at least $\fsub/2$ and $\epsilon$, respectively. The maximum over the intervals in~\eqref{eq:lamantin-stop-count} preserves the Lipschitz bound.

\vskip.2cm
\noindent{\bf 3.} \emph{The direction during a reflection.}
We detail the dimension-three estimates, since the comparison results of Sections~\ref{sec:solid} and~\ref{sec:cusp-probability} for the evolution were stated with a different range of dimensions. Use the corrected velocity $B$ of~\eqref{eq:unfolded-cutoff} with unfolding matrix $U$. The proof of Proposition~\ref{prop:lamantin-chamber} gives polynomial bounds on $U,U^{-1}$ and $-G(P_y,B)\asymp L^{-1}$, since the initial position differs from $\rho_0 P_y$ by a bounded amount. On each radial interval the free forces, the discarded terms and the time derivative of the active coefficient have the factor $e^{-c_2D^{1/3}}$ by~\eqref{eq:common-switching}. A fixed number of derivatives costs only polynomials, with the additional factor $\exp(CD^{2\delta}\log D)$ for one variation. For the latter assertion we use the split into active and inactive terms in Lemma~\ref{lem:linearized-wall-remainder} and the protected components in Lemmas~\ref{prop:linear-gravity-protected} and~\ref{prop:linear-symmetry-protected}, with~\eqref{eq:three-uniform-variation}. The exponential factors arise before taking the variation.

At a turn $v_A=0$ we have $\del_t v_A=\mu_A^2$ up to an exponentially small error and $z_A=O(\log D)$. Thus every turn is simple, and no zero of $v_A$ occurs at $z_A=\hsub/5$ since $|v_A|\geq\mu_A/2$ there. On a compact regular slab the preceding turns persist locally in the parameter by simplicity and separation. On both sides of the current turn the same expression~\eqref{eq:unfolded-incoming} applies with the matrix preceding that turn. Its time derivative contains only the discarded force and $\del_t\mu_A$, whose formula following~\eqref{eq:unfolded-incoming} has the same decay. In the transition region the quotient for $\mu_A-|v_A|$ has numerator $4C_A^2 e^{-2z_A}$ and denominator at least $\mu_A$. Where all cutoffs vanish, the least height is at least $\hsub/5$ by the choice preceding~\eqref{eq:unfolded-cutoff}. Including the turns, for the projected unit direction $\omega$ and a path parameter $\xi$ of unit speed in the initial norm we obtain
\bel{eq:lamantin-direction-variation}
 |\del_t\omega|\lesssim e^{-c_3D^{1/3}},\qquad
 |\partial_\xi\del_t\omega|\lesssim e^{-c_3D^{1/3}+C D^{2\delta}\log D}.
\ee
Here normalization costs a polynomial since the projected length is comparable to $L^{-1}$ by the constraint. Differentiating the integral for the increment adds the two endpoint terms with the same decay by Step~{\bf 2}. This verifies the last hypothesis of Lemma~\ref{lem:elephant-buffer} with $a=1/3$ and any $2\delta<b<1/3$.

\vskip.2cm
\noindent{\bf 4.} \emph{Separation on the entire surviving set.}
For any two paths reaching the shell, apply Lemma~\ref{lem:elephant-buffer} on each completed preceding shell. The total loss in the lower Lipschitz constant is bounded by $C\sum_{j\geq0}e^{-\sigma(2^jcL)^{1/3}}=o_L(1)$. Hence the parameter preimage of $I$ at fixed $\eta$ and noises has diameter at most $C|I|$ even on different components of the surviving set. For this comparison realize all the chart noises on their finite product space and hold the whole tuple fixed. Each parameter uses only the noise of its own chart, so integration gives exactly the original mixture. Integrate the bounded parameter density of Proposition~\ref{prop:lamantin-direction} in $\theta$, then in $\eta$ and the noises. This proves~\eqref{eq:lamantin-arc}.
\end{proof}

\subsection{The two probabilities and the choice of the time interval}
We can now estimate the geometric stops on the original parameter space. The estimate for the ridge is summable over the entire future. The estimate for the number of returns controls a growing interval of time. We give both bounds to distinguish their quantifiers.

\begin{theorem}[Selection of spatial centers on a growing time interval]\label{thm:lamantin-growing}
Take $n=3$, $1<s_{\rm seed}<s<2$, the logarithmic ridge thickness with $\beta>2$ and the law of Proposition~\ref{prop:lamantin-concentration}, with $B_L$ in~\eqref{eq:lamantin-preparation}. Sample the center independently with normalized reference volume on a fixed compact ball $K$ in the initial region. For the pointed developments on the prescribed doubled balls in the billiard-time gauge let $\mathcal E_{\rm r}$ and $\mathcal E_{\rm n}$ denote first contact at a finite time with the respective levels in~\eqref{eq:lamantin-stops}. For every $v\geq t_0$ one has
\bse
\bel{eq:lamantin-geom-prob}
 \mathbb P(\mathcal E_{\rm r})\lesssim_\beta(\log L)^{1-\beta/2},
\ee
\bel{eq:lamantin-count-prob}
 \mathbb P(\mathcal E_{\rm n},\,t_*\leq v)
 \lesssim_\beta \frac{1+\log((2+v)/(2+t_0))}{B_L}.
\ee
\ese
Consequently, for each fixed $0<\alpha<1$ there is $c_\alpha>0$ such that for every sufficiently large $L$ one can select a single original conditioned Gaussian law with the following property. With positive probability its projected vacuum datum admits pointed $s$-Gevrey rolling developments for a set of centers of normalized volume greater than $\alpha$ through the common time $v_L$ given by
\bel{eq:lamantin-time-law}
 2+v_L=(2+t_0)\exp(c_\alpha B_L).
\ee
The developments agree on overlaps. The law and datum are common to these centers.
\end{theorem}

\begin{proof}
\noindent{\bf 1.} \emph{Comparison on the last radial interval.}
Use $P=P_y$ and the direction $\omega_D$ at the first radius reached in $[D,2D)$. Put $q=U^{-1}\va/d$ and $k=P+\omega_D$. At each observation in this interval, including during an unfinished passage, we claim that for some $s$ with $|s-\log(D/L)|\leq C$ we have
\bel{eq:lamantin-phase-stopped}
 \operatorname{dist}_{\rm hyp}\bigl(\va/d,\operatorname{Fold}(P\cosh s+\omega_D\sinh s)\bigr)
 \lesssim D^{-1}(\log D)^{p}
\ee
for a fixed $p$. We allow $s$ to depend on the observation.

Indeed the variation estimate for $B$ in Step~{\bf 3} of Proposition~\ref{prop:lamantin-concentration} before normalization and the constraint give $B=\lambda k+O(\exp(-c_4 R^{1/3}))$, $\lambda=-G(P,B)\asymp L^{-1}$, on every visited shell $[R,2R)$ through the observation. We sum the drift from that shell to the first point of the last shell, or within the last shell itself. The length and jump estimates of Proposition~\ref{prop:lamantin-chamber} give $|q|\lesssim d/L$. Also $|G(q,B)|\lesssim1/d$ since the correction on a passage contributes at most $C z_A(\mu_A+|v_A|)/d$, with $z_A=O(R^{1/3})$ and $\mu_A\lesssim R^{-1}(1+\log R)^p$. Thus $-G(q,k)\lesssim L/d$ and $-G(q,P-\omega_D)\lesssim d/L$. The hyperbolic distance formula~\eqref{eq:unfolded-distance} places $q$ within a bounded distance of the comparison point at $\log(d/L)$.

Let $\Pi$ be the Lorentzian orthogonal projection onto the complement of the plane of $P,\omega_D$. For the unfolded normal $W=U^{-1}w_A$ we have $G(W,W)=2$ and $|G(q,W)|=z_A/d$ on the passage. In a frame at $q$ its components are bounded, hence also in the frame at the comparison point. The transverse direction is unchanged along the comparison geodesic, so $|\Pi W|\lesssim1$. Writing $\widetilde a=U^{-1}\va$, we see that between turns the derivative of $\Pi\widetilde a$ is exponentially small apart from a term of size at most $C(\mu_A-|v_A|)$, with bounded integral on any portion of a passage by Step~{\bf 2} of Proposition~\ref{prop:lamantin-chamber}. Each jump costs $O(1+\log R)$ by the turn height. Initial alignment gives $|\Pi\widetilde a(t_0)|\lesssim1$. Summing by the logarithmic count gives $|\Pi q|\lesssim D^{-1}(\log D)^p$, increasing $p$ if necessary. The distance to the geodesic is $\operatorname{arcsinh}|\Pi q|$, and the nearest point is within the stated range of $s$ by the bounded distance already proved. Folding gives~\eqref{eq:lamantin-phase-stopped}.

\vskip.2cm
\noindent{\bf 2.} \emph{Contact with a ridge.}
At first contact in this shell the point $p_*=\va/d$ satisfies $m(p_*)=2h_{\log}(d,p_*)\leq2h_{\log}(D,p_*)$. The error in~\eqref{eq:lamantin-phase-stopped} is $o((\log D)^{-\beta})$. Thus $\omega_D$ belongs to the logarithmic cone of Proposition~\ref{prop:geometric-cones} with a common bounded interval about $\log(D/L)$ and error $(\log D)^{-\beta}$. By~\eqref{eq:lamantin-arc} its mass is bounded by a constant times its angular length. Indeed domination on arcs gives domination on Borel sets by outer regularity, at each fixed center. The dimension-three bound~\eqref{eq:log-cone-angle} gives a cost $C(\log D)^{-\beta/2}$. Summation over $D=2^jcL$ and integration in $y$ give~\eqref{eq:lamantin-geom-prob}.

\vskip.2cm
\noindent{\bf 3.} \emph{A large number of returns requires a deep excursion.}
At first contact with the second level some $N_B(t_*)$ is at least $\epsilon B_L$. By Lemma~\ref{lem:lamantin-continuous} at least $\epsilon B_L/2$ entrances have occurred in the corresponding time interval. At its first entrance $l_j$, Step~{\bf 1} of Proposition~\ref{prop:three-count-growth} gives
\be
 n_B\lesssim 1+\vatot(l_j)|u_j|\lesssim 1+\vatot(l_j)/\rho(l_j).
\ee
In fact for large normalized position only walls $1,2$ occur, and each intervening flight covers height at least $cB/\vatot(l_j)$ at speed at most $C|u_j|$. For bounded normalized position the count is bounded. Hence at some observation no later than $t_*$ the normalized position has total component at least $c_5 B_L$. Assign that observation to its radial shell, which can precede the shell of contact.

The logarithm of the total component is $1$-Lipschitz in hyperbolic distance. By~\eqref{eq:lamantin-phase-stopped} the corresponding folded geodesic reaches total component at least $c_5B_L/2$ in an interval of bounded length. The angular bound for a cusp obtained from~\eqref{eq:cone-occupation} and~\eqref{eq:chamber-cusp-volume} is $C/B_L$ in dimension three. Only the comparison geodesic needs to be continued in the occupation argument. Applying~\eqref{eq:lamantin-arc} and summing over the $O(1+\log((2+v)/(2+t_0)))$ radial shells reached by time $v$ gives~\eqref{eq:lamantin-count-prob}.

\vskip.2cm
\noindent{\bf 4.} \emph{One law for the centers.}
The stopped events are measurable by finite-time continuous dependence and continuity of the two tests. One can exhaust the strict intervals by rational times and use the continuous traces at contact. By the two probability bounds we can choose $c_\alpha$ sufficiently small and then $L$ sufficiently large that $\mathbb P(t_*\leq v_L)<1-\alpha$. By Fubini, the expected normalized volume of the centers with $t_*>v_L$ is greater than $\alpha$. Thus it exceeds $\alpha$ with positive probability. The absolute continuity argument in Theorem~\ref{thm:elephant-centers} selects one original law, and the same domain of dependence argument gives agreement on overlaps.
\end{proof}

\paragraph{Timelike observers and the number of gravitational reflections.}
The selection just obtained gives a common spacetime region for the observers. The following lower bound on the number of gravitational reflections uses only the decrease of the total velocity. In particular it counts completed reflections and requires no estimate for the length of the last unfinished passage.

\begin{corollary}[Timelike observers through the selected time]\label{cor:lamantin-finite-observers}
Under the hypotheses and for the law of Theorem~\ref{thm:lamantin-growing}, with positive probability a Borel set of initial phase points of Liouville volume greater than $\alpha |B_1^3|\vol_{g_{\ehat}}(K)$ gives future unit timelike geodesics on $[t_0,v_L]$. Each has a tube of radius $r(t)$ in the common development. On the associated reference line the number $q_1(v)$ of completed gravitational reflections through $v\leq v_L$ satisfies
\bel{eq:lamantin-gravity-count}
 q_1(v)\log 3\ \geq\
 \frac12\log\frac{2+v}{2+t_0}
 -\frac{\beta}{2}\log\log v-C .
\ee
In particular one has $q_1(v_L)\gtrsim_\alpha B_L$ for $L$ sufficiently large.
\end{corollary}

\begin{proof}
\noindent{\bf 1.} \emph{The geodesics.}
On the positive probability event of Theorem~\ref{thm:lamantin-growing}, choose a compact subset of surviving centers of normalized volume greater than $\alpha$. Over it take the unit ball of reference covectors at time $v_L$ and apply the backward Hamiltonian flow~\eqref{eq:observer-hamiltonian}. The momentum estimate in Theorem~\ref{thm:elephant-observers} follows on this interval from the polynomial first derivative bounds and compression. The strict frame improvement in Step~{\bf 1} of~\autoref{prop:lamantin-concentration} gives the speed bound $\ell$ on the doubled balls. The displacement from the terminal center at time $t$ is at most $\int_t^{v_L}\ell(w)\,dw\leq r(t)/3$. Thus the smaller moving tube lies inside its doubled tube. The finite-time argument of Proposition~\ref{prop:liouville-surviving-centers} gives the stated volume by Hamiltonian invariance. If joint measurability is required, condition on this event and use inner regularity in the product of the data and the centers as in Theorem~\ref{thm:elephant-observers}, keeping a compact subset of joint measure greater than $\alpha$. Its fibers still have measure greater than $\alpha$ with positive probability.

\vskip.2cm
\noindent{\bf 2.} \emph{The decrease of the total velocity.}
At a complete reflection at wall $1$ the final total velocity equals $\vbtot+2\vb^1$ at entry up to a rapidly decreasing error. By the component bound~\eqref{fut-u-1} this is at least $\vbtot/3$ before the error. The same lower estimate holds for a partial reflection, since the total velocity is nonincreasing up to the discarded force and the normal velocity cannot exceed $\mu_1=|u_i|$ up to rapid errors. Equivalently, on this passage $\vbtot+v_1/2$ is constant to that accuracy, where $v_1=2\vb^1$. At walls $2,3$ the total velocity is preserved to the same accuracy.

The errors remain summable after division by the total velocity, since $Y\lesssim\vatot\vbtot$, $Y\asymp1$ and $\vatot$ is polynomially bounded. Summing on the logarithmic scale, including at most one incomplete reflection, we obtain
\be
 \vbtot(v)\gtrsim L^{-1}3^{-q_1(v)} .
\ee
On the other hand, $\vbtot\lesssim\vatot/(2+t)$ by causality and $Y\lesssim1$. By~\eqref{eq:geometric-ridge-bounds} with logarithmic thickness we have $\vatot\lesssim\sqrt{2+t}\,(\log t)^{\beta/2}$. Comparing the two bounds and using $2+t_0\asymp L^2$ proves~\eqref{eq:lamantin-gravity-count}. The last assertion follows from~\eqref{eq:lamantin-time-law} since $\log B_L=o(B_L)$.
\end{proof}

\section{Higher derivatives along an alternation of the first two walls}\label{sec:hd-excursion-logs}
\subsection{The radii for the two logarithms on a long excursion}
\label{subsec:lamantin-log-window}

\paragraph{The incoming velocities.}
The contact $\mathcal N=\epsilon$ need not indicate a loss of regularity. To continue beyond it we return to the estimates for the velocity at fixed switching times. We keep the values of $S,T$ separate from the positive orders of $\log|S|,\log|T|$. During a reflection we use only the logarithm of the active coefficient. We first estimate the term in the change of radius that involves a single derivative of the velocity or the frame.

We use the numbering of Proposition~\ref{prop:st-log-wall} on an interval
\be
 L^8\leq D/\ell^{b_0}\leq 2+t\leq D,\qquad \ell=1+\log D ,
\ee
where $b_0>0$ is fixed. We number only the $m\geq2$ entrances at walls $1,2$ and include all intervening passages at wall $3$. Thus $\mathcal J$ records changes between the two labels after omission of wall $3$. For $h\in\mathcal J$, $h<m$, we write $\nu_h=|(ST)(l_h,x_*)|/4$. For the multipliers $\mathcal U_{bh}$ in~\eqref{eq:st-log-signed-rows} we use the expansion
\bel{eq:lamantin-split-orders}
 U_h^+(r)=r A_h+U_h^{\geq2}(r),\qquad
 A_h=\sum_{k,j}\max_{h<b\leq m}
 \bigl|\ehat_k(\mathcal U_{bh})_j(x_*)\bigr|.
\ee
Here $U_h^{\geq2}$ is the sum from order two through $p_{h+1}$ with the weights $r^k/(k!)^s$. At each ordered derivative we take the maximum before summing. We write $G_1=\log|C_{A_1}(l_1)|$ for the logarithm of the active coefficient at the first entrance, and use $p_h=J+2+2(m-h)$ with $J$ from~\eqref{eq:three-backward-orders}. We first treat the spatial estimates for the solution.

\begin{lemma}[First derivatives for all later entrances]\label{lem:lamantin-linear-cost}
For the data of Proposition~\ref{prop:lamantin-direction}, take the bootstrap bounds of Section~\ref{subsec:three-quadratic} with logarithmic thickness, $\beta>2$. Assume the numerator estimate~\eqref{eq:three-entry-numerator} at the entrances strictly preceding $l_1$. Up to the stopping time~\eqref{eq:lamantin-stops} one has
\bel{eq:lamantin-linear-cost}
 \sum_{\substack{h\in\mathcal J\\h<m}}\log\Bigl(1+\frac{A_h}{2\nu_h}\Bigr)
 \lesssim \log\ell .
\ee
On a longer bootstrap interval, without the count condition, suppose that $2<\beta<5$ and that at the indicated changes one has
\bel{eq:lamantin-weaker-product}
 \nu_h\gtrsim \ell^{-a}\sqrt{1+\mathcal V(B)/B_L^2},
 \qquad B\leq 2+l_h<2B,\qquad 0\leq a<(5-\beta)/4 ,
\ee
with $B$ dyadic. Then the sum in~\eqref{eq:lamantin-linear-cost} is $O(\ell^{a+(\beta-1)/4}\log\ell)=o(\ell)$.
\end{lemma}

The left side dominates the necessary sum in~\eqref{eq:st-log-necessary}. The extra hypothesis~\eqref{eq:lamantin-weaker-product} concerns only products at changes. It places no lower bound on an inactive coefficient during a passage.

\begin{proof}
\noindent{\bf 1.} \emph{The two factors of the multiplier.}
By transport of the pairings in Proposition~\ref{prop:lamantin-direction}, for each fixed field $X=\ehat_k$ we have $|G(X\vb,X\vb)|\lesssim B_L^{-2}$ at the entrances. The longitudinal estimate in Step~{\bf 2} of Lemma~\ref{lem:three-longitudinal} gives $|G(\va,X\vb)|\lesssim L+\qnum(t)\ell$. The dual norm of the first component is bounded, since $\va^1/\rho$ is bounded in the chamber. Using $\rho^2\asymp 2+t$, the logarithmic count and $L^8\leq 2+t$, we obtain at all the indicated entrances
\bse
\be
 |\ehat\vb^1|\lesssim B_L^{-1}+D^{-1/4}\ell^C,\qquad
 |\vb^1|\lesssim D^{-1/2}\ell^C.
\ee
The second bound follows from the estimate of the total velocity. Here and below $C$ in an exponent of $\ell$ denotes a fixed power. By~\eqref{eq:three-frame-derivative}, at $l_1$ we have $\|\ehat P\|_\infty\lesssim D^{1/3}\ell^C$. Indeed each earlier product $u_i\ehat C_i$ costs at most $(2+l_i)^{-1/2+5/6}$ times a power of $\ell$ by the assumed numerator estimate and the speed bound. Differentiating~\eqref{eq:st-log-signed-rows} at fixed times therefore gives
\bel{eq:lamantin-all-first}
 A_h\lesssim B_L^{-1}+D^{-1/6}\ell^C,\qquad
 U_h^0\lesssim D^{-1/2}\ell^C .
\ee
\ese
No summation over the later index $b$ is needed.

\vskip.2cm
\noindent{\bf 2.} \emph{Summation over changes.}
Put $\pi_B=(B_L^2+\mathcal V(B))^{-1/2}$. Before or at the stop we have $\sqrt{\zeta_h}\asymp B_L^{-1}$ by Proposition~\ref{prop:lamantin-direction}. Applying Proposition~\ref{prop:lamantin-drift} with each $h$ as last entrance gives~\eqref{eq:lamantin-weaker-product} with $a=0$. Here $h$ denotes the global rank when used as the last entrance in that proposition. The directional condition follows from~\eqref{eq:lamantin-count-implies}. Moreover $n_B\pi_B\lesssim1$ by~\eqref{eq:lamantin-count-compare}. Without the count, the radial integration in Proposition~\ref{prop:three-count-growth} gives $\ell\lesssim B_L^2+\mathcal V(B)$ on occupied intervals, since $\xi_L^{-1}\leq L\leq B_L$. By~\eqref{eq:three-return-mass} we obtain
\be
 n_B\pi_B\lesssim \pi_B+\ell^{\beta/4}\pi_B^{1/2}
 \lesssim \ell^{(\beta-1)/4}.
\ee
In either case $\log(1+x)\leq x$ and~\eqref{eq:lamantin-all-first} bound the sum on one dyadic interval by $C\ell^a n_B\pi_B+O(D^{-1/6}\ell^{C+a})$. There are $O(\log\ell)$ such intervals. This proves both estimates.
\end{proof}

\paragraph{The radius required by the higher derivatives.}
If in~\eqref{eq:st-log-spend} we keep only $p_h^{s-1}U_h^0+r A_h$, the backward calculation starts with $r_m=D^{-1/2}$ and gives
\be
 r_h=\Bigl(1+\frac{A_h}{2\nu_h}\Bigr)r_{h+1}
           +\frac{p_h^{s-1}U_h^0}{2\nu_h}
\ee
at a change, with $r_h=r_{h+1}$ otherwise. The sum of the additive terms is $O(D^{-1/2}\ell^C)$ by~\eqref{eq:lamantin-all-first} and $p_h\lesssim\ell^{1+\beta/2}$. The product of the multipliers is the exponential of the sum in Lemma~\ref{lem:lamantin-linear-cost}. Thus $r_2\lesssim D^{-1/2}\ell^C$ up to the stop and $r_2\leq D^{-1/2+o(1)}$ under~\eqref{eq:lamantin-weaker-product}. This calculation omits the derivatives of the inverse product and the orders starting at two. We give a sufficient test for including both.

\begin{proposition}[A sufficient comparison at the incoming radius]\label{prop:lamantin-radius-check}
In dimension $3$, take the pointed development and the interval of Proposition~\ref{prop:st-log-wall} in the billiard gauge. Suppose the data at $l_1$ satisfy~\eqref{eq:st-log-wall-data} at $R_{\rm in}=D^{-1/2+o(1)}$ and take $M$ as in~\eqref{eq:st-log-first} with~\eqref{eq:st-log-signed-input} at this radius. For $h\in\mathcal J$, $h<m$, choose $0<\tau_h\leq1$ and put $x_h=\tau_h M/\nu_h$. Starting with $q_m=D^{-1/2}$, define $q_h$ backwards down to $h=2$ by
\bel{eq:lamantin-affine}
 q_h=\max\Bigl\{\frac{q_{h+1}}{\tau_h},\
 q_{h+1}+
 \frac{\bigl(p_h^{s-1}+\Phi_s(x_h)-1\bigr)U_h^0+
              \Phi_s(x_h) A_h q_{h+1}}{2\nu_h}\Bigr\}
\ee
at changes and $q_h=q_{h+1}$ otherwise. Suppose one has $2q_2\leq R_{\rm in}$ and
\bel{eq:lamantin-quadratic}
\begin{aligned}
 |G_1|_{R_{\rm in},p_1,+}+\sum_{\substack{h\in\mathcal J\\h<m}}\Psi_s(x_h)&=o(\ell^s),\\
 \sum_{\substack{h\in\mathcal J\\h<m}}
 \frac{\Phi_s(x_h) U_h^{\geq2}(2q_{h+1})}{2\nu_h q_h}&\leq 1 .
\end{aligned}
\ee
Then one can choose radii satisfying~\eqref{eq:st-log-spend} at every change, with $q_h\leq R^{(h)}\leq2q_h$ for $2\leq h\leq m$. In particular the derivative of the last active coefficient satisfies~\eqref{eq:st-log-wall-conclusion}, also when a final passage at wall $3$ follows $l_m$.
\end{proposition}

\begin{proof}
Denote the summand in the second inequality of~\eqref{eq:lamantin-quadratic} by $e_h$, with $e_h=0$ at the other indices. Put $c_h=1+\sum_{j=h}^{m-1}e_j$ and take $R^{(h)}=c_h q_h$ for $h\geq2$, $R^{(1)}=R^{(2)}$. Thus $1\leq c_{h+1}\leq c_h\leq2$. At a change the ratio $R^{(h+1)}/R^{(h)}$ is at most $\tau_h$. The value of $M$ recomputed at $R^{(1)}$ can only decrease. Consequently $\Phi_s$ and $\Psi_s$ at the required argument are bounded by their values at $x_h$.

Write $r=R^{(h+1)}$. Multiplying the second expression in the maximum by $c_{h+1}$ covers the constant term and the term linear in $r$. The remaining difference in the two radii contributes
\be
 2\nu_h(c_h-c_{h+1})q_h
   =\Phi_s(x_h) U_h^{\geq2}(2q_{h+1})
   \geq \Phi_s(x_h) U_h^{\geq2}(r).
\ee
This proves~\eqref{eq:st-log-spend}. All radii lie between $D^{-1/2}$ and $R_{\rm in}$. The data at the first entrance can be restricted to $R^{(1)}$, and the first inequality in~\eqref{eq:lamantin-quadratic} gives~\eqref{eq:st-log-wall-size}. Proposition~\ref{prop:st-log-wall} now applies.
\end{proof}

\paragraph{The contribution of the second derivatives of the velocity.}
We make the last sum in~\eqref{eq:lamantin-quadratic} more explicit for the prepared data. In the notation of Lemma~\ref{lem:lamantin-linear-cost}, let $V_{bh}=\sigma_h(\vb^1(l_h)-\vb^1(l_b))$ and use the same maximum for each derivative. For $D^{-1/2}\leq r\leq R_{\rm in}=D^{-1/2+o(1)}$, through $p_{h+1}$, we have
\bel{eq:lamantin-high-velocity}
 |(V_{bh})_{b>h}|_{r,\geq2}
 \lesssim \ell^C r^2\bigl(\sqrt D\,B_L^{-2}+D^{1/6}+r\sqrt D/L\bigr).
\ee
Indeed $V_{bh}$ is a signed sum of the incoming speeds through $b-1$ up to the errors of Step~{\bf 1} of Proposition~\ref{prop:st-log-wall}. At order two the projection~\eqref{eq:three-transverse-second} gives the first two terms. The mixed pairing in that projection is $O(B_L^{-2})$ by transport from the initial surface. The normal component of $\va^\circ$ costs at most $C((2+l_i)^{1/6}+(l_i-t_0)|u_i|)$, and the projected remainder costs a power of $\ell$. For the orders starting at three we use the third derivative estimate in Step~{\bf 1} of Proposition~\ref{prop:three-initial-jets} as in~\eqref{eq:three-backward-velocity}. Only the estimate for the whole reflection product in that step is used here. It acts on the initial third derivatives and the summable defects at a fixed smaller radius of order $s_*$, before the restriction $m\xi_L\leq c$ is used for the wall coefficients. After taking out $r^3$, the change from order $s_*$ at a fixed smaller radius $R_*$ to order $s$ through $p_1$ costs a bounded factor since $r p_1^{s_*-s}/R_*=o(1)$. Summing over the completed passages costs only a power of $\ell$.

At the first entrance write $P=P_{3,1}$ and suppress the order $p_{h+1}$ in the norms. Splitting the product according to the number of derivatives on $V_{bh}$ gives
\bel{eq:lamantin-high-frame}
\begin{aligned}
 U_h^{\geq2}(r)\ \lesssim\ \ell^C\bigl(&D^{-1/2}|P|_{r,\geq2}
 + r (B_L^{-1}+D^{-1/4})|P|_{r,+}\\
 &+ r^2(\sqrt D\,B_L^{-2}+D^{1/6}+r\sqrt D/L)\|P\|_r\bigr).
\end{aligned}
\ee
In particular, at $r=2q_{h+1}\leq R_{\rm in}$, after division by $q_h$ the terms with $D^{1/6}$ and $r\sqrt D/L$ cost $D^{-1/3+o(1)}$ or less under~\eqref{eq:st-log-wall-data}. If the first bound of~\eqref{eq:lamantin-quadratic} holds, they give $o(1)$ in the second sum. Indeed $\nu_h^{-1}\lesssim\ell^2$ at changes by the two active margins. The factors $\Phi_s(x_h)$ cost only powers of $\ell$. Indeed with $a_k=x^k/(k!)^{s-1}$ we have $\sum_{k\geq1}k^{s-1}a_k=x\Phi_s(x)$. By H\"older's inequality and $x\leq\Psi_s(x)$ we obtain
\be
 \Phi_s(x)-1\leq \Psi_s(x)^{(s-1)/s}\bigl(x\Phi_s(x)\bigr)^{1/s}
 \leq\Psi_s(x)\Phi_s(x)^{1/s}.
\ee
We next estimate the term with coefficient $B_L^{-2}$ and the derivatives of the incoming frame on an alternation.

\filbreak
\subsection{Second derivatives on an alternation of the two walls}
\label{subsec:lamantin-second}

\paragraph{The sign of the velocity difference.}
In~\eqref{eq:lamantin-quadratic} we take a maximum over later entrances before we sum over changes of wall. We now compute the part of this maximum coming from two spatial derivatives. Throughout this subsection we use a single alternation of walls $1,2$ without an intervening visit to wall $3$. Only the entrances $1,\ldots,m$ need be observed. We take $D=2+l_m$, use the time range of Section~\ref{subsec:lamantin-log-window} and allow the last bounce to be unfinished. We use $L^8\leq 2+l_1$ and $D/(2+l_1)\leq\ell^{b_0}$ separately, as in the proof of~\autoref{lem:lamantin-linear-cost}. All derivatives are taken at fixed times and evaluated at $x_*$. As before, $P=P_{3,1}$ gives the components of $E_1=\ve_3(l_1)$ in the fixed frame. In particular $P^3=1$ by the hierarchy property of Definition~\ref{def:Iwasawa}.

Write $U_h^{[2]}(r)$ for the term of order exactly two in~\eqref{eq:lamantin-split-orders}. The following lemma computes it from at most three indices for each $h$. Taking the maximum thus introduces no factor proportional to the number of subsequent reflections.

\begin{lemma}[Second derivatives at the ends of the alternation]\label{lem:lamantin-ends}
Take the prepared data and bootstrap bounds of Lemma~\ref{lem:lamantin-linear-cost}. Assume only $|\ehat P|\lesssim D^{1/3}\ell^C$ at entry in place of the earlier numerator bound. Neither the count nor~\eqref{eq:lamantin-weaker-product} is needed. For $2\leq h<m$, let $j_h$ and $k_h$ be the last indices of the parity of $h$ up to $m-1$ and $m$, respectively. For each ordered pair $X,Z$ of fixed fields and each component $j$ one sets
\bel{eq:lamantin-second-data}
 w_i=XZ(u_iP^j),\qquad
 \mathcal E_h(w)=\max\Bigl\{|w_h|,\frac{|w_h+w_{j_h}|}{2},
                                     \frac{|w_h-w_{k_h}|}{2}\Bigr\}.
\ee
Then for every fixed $N>0$ one has
\bel{eq:lamantin-second-ends}
 \frac{2^s}{r^2}U_h^{[2]}(r)
 =\sum_{X,Z,j}\mathcal E_h(w)+O_N(D^{-N}) .
\ee
Moreover, writing $Y_1=Y(l_1,x_*)$ for the radial pairing and $G$ for the Lorentzian form, one has
\bel{eq:lamantin-second-shape}
 w_i=|u_i|\Bigl((l_i-t_0)
       \frac{G(X\vb,Z\vb)(l_1,x_*)}{Y_1}P^j-XZP^j\Bigr)
       +O(D^{1/3}\ell^C).
\ee
In the third component the remainder can be replaced by $O(D^{1/6}\ell^C)$.
\end{lemma}

\begin{proof}
\noindent{\bf 1.} \emph{The two parities.}
The reflections preserve $\vb^1+\vb^2$. By Step~{\bf 3} of Lemma~\ref{lem:st-log-actual}, at fixed times the $u_i$ agree with the arithmetic progression~\eqref{eq:st-log-affine} through two derivatives up to rapidly decreasing errors. Multiplication by the same $P^j$ and differentiation preserve this property, since the derivatives of the frame cost only powers of $D$. The signed difference in~\eqref{eq:st-log-signed-rows} gives
\bel{eq:lamantin-parities}
 XZ(\mathcal U_{bh})_j
 =\sum_{i=h}^{b-1}(-1)^{i-h}w_i+O_N(D^{-N})
 =\frac12
 \begin{cases}
 w_h+w_{b-1},& b-h\ \text{odd},\\
 w_h-w_b,& b-h\ \text{even}
 \end{cases}
 +O_N(D^{-N}).
\ee
Indeed each consecutive pair contributes minus the common difference. The absolute value of each affine expression is maximal at an endpoint of its parity class. For even length we can include the empty sum, which has value zero. For odd length we must include $b=h+1$, which gives $w_h$. This proves~\eqref{eq:lamantin-second-ends}, with the maximum taken separately for each ordered derivative. The use of $u_m$ in the even case requires only its value and derivatives at entry.

\vskip.2cm
\noindent{\bf 2.} \emph{Projection of the velocity derivative.}
We apply~\eqref{eq:three-transverse-second} at $l_i$. The normal component of $\va^\circ$ is $z_{A_i}(l_i)-(l_i-t_0)u_i$, with $z_{A_i}(l_i)=O(D^{1/6})$. The projected remainder costs a fixed power of $\ell$. The differentiated reflections preserve the mixed pairing up to rapidly decreasing errors, while the change of $Y$ from $l_1$ is $O(D^{-1/2}\ell^C)$ by the displacement formula in Lemma~\ref{lem:three-common-angular}. Since $u_i<0$, we obtain
\begin{equation*}
 XZu_i=(l_i-t_0)|u_i|\frac{G(X\vb,Z\vb)(l_1,x_*)}{Y_1}
        +O(D^{1/6}\ell^C).
\end{equation*}
The mixed terms in the product rule cost $O(D^{1/3}\ell^C)$ by the hypothesis on $\ehat P$ and the velocity estimate in Step~{\bf 1} of Lemma~\ref{lem:lamantin-linear-cost}. They vanish for $j=3$. This proves~\eqref{eq:lamantin-second-shape}.
\end{proof}

\paragraph{The size of the second-order contribution.}
The two parities remove the loss from summing over the later index $b$. There is still a sum over $h$ in~\eqref{eq:lamantin-quadratic}. Denote by $\mathcal Q_2$ its contribution of order exactly two. To compare it with the available radius, put
\bel{eq:lamantin-second-scales}
 Q_h=\sqrt D\,q_h,\qquad v=\sqrt D\,|u_1|,\qquad
 \mathcal W=\sum_{h=2}^{m-1}\frac{\Phi_s(x_h)Q_{h+1}^2}{\nu_h Q_h}.
\ee
Here $v$ is a normalized speed. In the rest of this subsection assume $D/\lambda\leq 2+l_i\leq D$ for a fixed $\lambda>1$. Constants can depend on $\lambda$. Step~{\bf 1} of Lemma~\ref{lem:three-speed-ratios} gives $|u_i|\asymp |u_1|$ on this interval. That comparison uses only the displacement and the constraint at the observed entrances.

\begin{proposition}[Upper and lower bounds for the cost of two derivatives]\label{prop:lamantin-second-cost}
Take the hypotheses of Lemma~\ref{lem:lamantin-ends} on the indicated interval of comparable times. Assume $2q_2\leq R_{\rm in}=D^{-1/2+o(1)}$ and the first bound of~\eqref{eq:lamantin-quadratic}. For some fixed $c,C>0$ one has
\bel{eq:lamantin-second-cost}
 c\,v\Bigl(B_L^{-2}+\frac{|\ehat^2 P|}{D}\Bigr)\mathcal W-D^{-1/7}
 \leq\mathcal Q_2
 \leq C\,v\Bigl(B_L^{-2}+\frac{|\ehat^2 P|}{D}\Bigr)\mathcal W+D^{-1/7}
\ee
for $D$ sufficiently large. Here the bars sum the components and the ordered pairs of derivatives.
\end{proposition}

\begin{proof}
The matrix of pairings $G(X\vb,Z\vb)(l_1,x_*)/Y_1$ has norm comparable to $B_L^{-2}$. The upper bound follows from Proposition~\ref{prop:lamantin-direction}. For the lower bound evaluate the matrix on the bounded components of $E_1$ and use $\zeta_1\asymp B_L^{-2}$. Moreover $(l_i-t_0)|u_i|\asymp\sqrt D\,v$. Thus~\eqref{eq:lamantin-second-shape} bounds the sum of the maxima in~\eqref{eq:lamantin-second-ends} by
\begin{equation*}
 C\sqrt D\,v\bigl(B_L^{-2}+D^{-1}|\ehat^2 P|\bigr)+O(D^{1/3}\ell^C).
\end{equation*}
Conversely take just $b=h+1$. The third component gives a lower bound $c\sqrt D\,v B_L^{-2}-O(D^{1/6}\ell^C)$. For every other component we subtract $P^j$ times this third component from $XZ(u_hP^j)$. The velocity Hessian cancels and the difference is $u_h XZP^j+O(D^{1/3}\ell^C)$. Since $P$ is bounded, this gives the lower bound for the frame term as well. Half the sum of the two lower bounds suffices.

Substitution at $r=2q_{h+1}$ multiplies the maximum for each $h$ by $2^{1-s}\Phi_s(x_h)Q_{h+1}^2/(\sqrt D\,\nu_h Q_h)$. By the argument following~\eqref{eq:lamantin-high-frame}, the factors $\Phi_s(x_h)$ and $\nu_h^{-1}$ cost only powers of $\ell$. Since $Q_{h+1}\leq Q_h\leq D^{o(1)}$, the total error is $D^{-1/6+o(1)}$. This proves~\eqref{eq:lamantin-second-cost}.
\end{proof}

\paragraph{The restriction on a long alternation.}
We record the consequence for a choice of radii in~\eqref{eq:lamantin-affine}. The second part of the calculation permits every choice of the ratios $\tau_h$. Thus decreasing the ratios at a few entrances cannot remove the restriction in the interior of a long alternation.

\begin{corollary}[A necessary bound on the number and speed of the reflections]\label{cor:lamantin-second-threshold}
In Proposition~\ref{prop:lamantin-second-cost} suppose $m\geq4$ and $\nu_h\asymp a$ for $2\leq h<m$. Put
\bel{eq:lamantin-threshold}
 \mathcal T=\frac{m v}{a}
       \Bigl(1+p_2^{s-1}\frac{m v}{a}\Bigr)
       \Bigl(B_L^{-2}+\frac{|\ehat^2 P|}{D}\Bigr).
\ee
\begin{enumerate}
\item If $\tau_h=1$, $M\lesssim a$ and $m/(aB_L)\lesssim1$, one has
$c\mathcal T-D^{-1/7}\leq\mathcal Q_2\leq C\mathcal T+D^{-1/7}$, with fixed positive constants.
\item For arbitrary $0<\tau_h\leq1$, if $m\geq 4(2+\lceil\log_2\ell\rceil)$ and $\mathcal Q_2\leq1$, one necessarily has $\mathcal T\lesssim1$. In particular one has
\bel{eq:lamantin-obstruction}
 p_2^{(s-1)/2}\,\frac{m v}{a B_L}\lesssim1 .
\ee
\end{enumerate}
\end{corollary}

The restriction is on the sufficient test~\eqref{eq:lamantin-quadratic}. Failure of that test would leave open the actual behavior of the two coefficients.

\begin{proof}
\noindent{\bf 1.} \emph{The choice $\tau_h=1$.}
Pairing the speeds at order zero as in~\eqref{eq:lamantin-parities} gives $\sqrt D\,U_h^0\asymp v$. The lower bound uses $b=h+1$ and $P^3=1$. As $p_h\asymp p_2$ by~\eqref{eq:three-backward-orders}, the recurrence~\eqref{eq:lamantin-affine} for every choice of $\tau_h$ gives
\bel{eq:lamantin-q-lower}
 Q_h\geq 1+c(m-h)p_2^{s-1}v/a .
\ee
For the first choice, $\Phi_s(x_h)$ is bounded. The sum of $A_h/a$ is bounded by~\eqref{eq:lamantin-all-first} since $a^{-1}\lesssim\ell^2$. Iterating the upper estimate in the same recurrence gives $Q_h\lesssim 1+(m-h)p_2^{s-1}v/a$. Thus
$\mathcal W\asymp(m/a)(1+m p_2^{s-1}v/a)$. For the lower bound we use just the indices $2\leq h\leq\lfloor m/2\rfloor$, where $m-h-1\geq m/4$. Proposition~\ref{prop:lamantin-second-cost} gives the first conclusion.

\vskip.2cm
\noindent{\bf 2.} \emph{Arbitrary ratios.}
Set $z_h=(v/a)(B_L^{-2}+D^{-1}|\ehat^2P|)Q_h$. By the lower bound in~\eqref{eq:lamantin-second-cost} and $\Phi_s\geq1$ we have
\begin{equation*}
 \sum_{h=2}^{m-1}\frac{z_{h+1}^2}{z_h}\lesssim1.
\end{equation*}
In particular $z_{h+1}\leq C\sqrt{z_h}$. The frame has polynomial derivatives on the bootstrap interval, so $\log^+z_2=O(\ell)$. Iterating the square root gives $z_k\lesssim1$ for $k=2+\lceil\log_2\ell\rceil$. By Cauchy--Schwarz we obtain
\begin{equation*}
 \Bigl(\sum_{h=k+1}^m z_h\Bigr)^2
 \lesssim \sum_{h=k}^{m-1}z_h
 \leq C+\sum_{h=k+1}^m z_h .
\end{equation*}
The sum is therefore bounded. Applying~\eqref{eq:lamantin-q-lower} between $k+1$ and $\lfloor m/2\rfloor$ proves $\mathcal T\lesssim1$ and hence~\eqref{eq:lamantin-obstruction}.
\end{proof}

\paragraph{The incoming frame and the two logarithms.}
We now check the full sum in~\eqref{eq:lamantin-quadratic} for a range of alternations. We use the count of Part~II only up to the first entrance of the alternation. We first record the radius and the bounds available at that entrance. For a small fixed $c_0>0$ we set
\bel{eq:lamantin-entry-radius}
 \mathcal R=c_0\min\{\sqrt L,\ell^{\,4+2\beta}\},\qquad
 R_{\rm in}=\mathcal R/\sqrt D .
\ee
The second term in the minimum keeps this radius within $D^{-1/2+o(1)}$ uniformly in $L$.

\begin{lemma}[Bounds inherited from the preceding reflections]\label{lem:lamantin-frame-start}
Assume the preparation of Proposition~\ref{prop:lamantin-direction}, the bootstrap bounds of Section~\ref{subsec:three-quadratic} with logarithmic thickness and the directional count~\eqref{eq:three-direction-count} through $l_1$. For $L^8\leq 2+l_1$ and $D/\lambda\leq 2+l_1\leq D$, let $a=|H_1(x_*)|$ with $H_i=(ST)(l_i)/4$. At $l_1$, through order $p_1$ and at radius $2R_{\rm in}$, one has
\bel{eq:lamantin-frame-start}
 a\gtrsim 1,\qquad
 |G_1|_++a^{-1}|H_1|_+\lesssim 1,\qquad
 \|(F,1/C_{A=3})(l_1)\|\lesssim\ell^C,\qquad
 |P|_+\lesssim D^{-1/8}.
\ee
Here $F$ is the list in~\eqref{eq:upper-transfer} and $P=P_{3,1}$. The bounds hold for $c_0$ sufficiently small.
\end{lemma}

\begin{proof}
\noindent{\bf 1.} \emph{The orders used at earlier entrances.}
Temporarily use the global indices and write $\widetilde t_i=2+l_i$. Let $j$ be the first entrance with $\widetilde t_j\geq\sqrt D$. By the passage estimate~\eqref{eq:passage-size-ridge} and $\rho^2\asymp2+t$, we have $\widetilde t_j\lesssim\sqrt D\,\ell^C$. Indeed each passage starting at a free exit has time ratio at most a fixed power of $\ell$. To pass between two entrances we can apply this twice. The initial time satisfies $2+t_0\asymp L^2\lesssim D^{1/4}$.

At each entrance from $j$ through the first entrance of the chosen alternation, take the auxiliary radius $r_i=c_1\sqrt{L/\widetilde t_i}$ with $c_1$ fixed and small. The weights in Steps~{\bf 2} and~{\bf 3} of Proposition~\ref{prop:three-block-entrances} dominate the sums in the fixed fields through order $p_1+2$ at $r_i$. Indeed $p_1+2\lesssim\ell^{1+\beta/2}<\widetilde t_i^\kappa$ for large $D$. In~\eqref{eq:three-speed-loss} the radius times the factor $\sqrt L/\chi_i$ for each fixed field is $\omega_i\sqrt{L/\widetilde t_i}$, with $\omega_i$ bounded below. Before the global index $i_0$ the same conclusion follows from~\eqref{eq:three-adaptive-scale} and Proposition~\ref{prop:three-initial-jets}, since the logarithmic count there is at most a power of $\log L$. A fixed reduction of $c_1$ absorbs the change of convention for sums over derivatives. We choose $c_0$ so that $4R_{\rm in}\leq r_i$.

In these auxiliary norms the cited estimates give $\|F_i\|\lesssim \widetilde t_i^{1/16}$, bounded norms of the frame and its inverse, $\|1/C_i\|\lesssim\ell$ for the active coefficient and $\|u_i\|\lesssim\sqrt{L/\widetilde t_i}$. For the last bound before $i_0$ use the order-zero estimate and $\|\ehat u_i\|_i\lesssim L|u_i|+\chi_i^{-1}$ in Step~{\bf 1} of Proposition~\ref{prop:three-initial-jets}. At the first local entrance the product bound is Proposition~\ref{prop:lamantin-drift}. The positive sums of the two logarithms are bounded by Step~{\bf 3} of Proposition~\ref{prop:three-block-entrances}. Exponentiating their sum after removal of its constant term gives $|H_1|_+\lesssim a$. The same step for the protected coefficient gives a bounded norm of $1/C_{A=3}$ there.

\vskip.2cm
\noindent{\bf 2.} \emph{Restriction and transport.}
At the entrance $j$ restriction to $2R_{\rm in}$ gains a factor at most $C\sqrt{\widetilde t_j/D}$ on positive orders. Thus the positive sum of $F_j$ costs at most $D^{-7/32+o(1)}$, while the values cost at most $\ell^C$ by~\eqref{eq:three-zero-target} and~\eqref{std-rolling-zero}. On each subsequent completed passage the integral $I_i$ costs at most $C\ell\sqrt{L/\widetilde t_i}$ at $r_i$ by~\eqref{eq:upper-primitive}. At $2R_{\rm in}$ its derivative costs at most $C\ell$ since $\sup_{k\geq0}(k+1)^s2^{-k}<+\infty$. The discarded terms remain rapidly decreasing in these sums. Indeed the proof of Lemma~\ref{lem:st-log-actual} first estimates them at a sufficiently small polynomial radius. The change to the present weights costs at most $\exp(C(p_1+2)\ell)$, which is absorbed by the exponential at $\widetilde t_i\geq\sqrt D$.

There are at most $\ell^C$ transfers. Their integral norms sum to at most $\ell^C\sqrt L\,D^{-1/4}\leq D^{-3/16+o(1)}$. In~\eqref{eq:upper-transfer} the frame changes only algebraically. This proves the claimed bound on its positive orders. For the other components the product of the algebraic factors stays bounded and the spatial terms add at most a power of $\ell$, since they involve the bounded frame and one derivative of $I_i$. This proves~\eqref{eq:lamantin-frame-start}.
\end{proof}

\paragraph{A test using only the velocities after the first entrance.}
In the product $H_b$ the leading change involves an ordinary sum of differentiated speeds. The terms in which we differentiate a logarithm have the alternating multipliers of Lemma~\ref{lem:lamantin-ends}. This distinction gives an estimate up to the first possible failure of a lower bound for $H_b$. With $a=|H_1(x_*)|$ and $E_1=\ve_3(l_1)$ define, at the center,
\bel{eq:lamantin-prediction}
 d_b=\Bigl|H_1+\frac12\sum_{i=1}^{b-1} E_1 u_i\Bigr|,
 \qquad
 \Theta=\sum_{h=2}^{m-1}\frac{1}{B_L d_h}.
\ee
We use $\Theta$ when the denominators are positive. There is no derivative of a later coefficient in these quantities.

\begin{proposition}[The logarithmic estimates along one alternation]\label{prop:lamantin-signed-window}
Let $n=3$, $1<s<2$, $2<\beta<2s$ and $0<\delta_0<1$. Consider a pointed rolling development in the billiard gauge on the balls of Section~\ref{subsec:three-quadratic} with the data of Proposition~\ref{prop:lamantin-direction}. Assume the bootstrap bounds through an alternation of $m\geq4$ entrances at walls $1,2$ with $L^8\leq 2+l_1$, $D=2+l_m$ and $2+l_1\geq D/\lambda$. Impose the directional count~\eqref{eq:three-direction-count} only through $l_1$. There are fixed $C_*>0$ sufficiently large and $c_*>0$ sufficiently small such that if
\bel{eq:lamantin-signed-test}
 d_b\geq\delta_0 a\quad(2\leq b\leq m),\qquad
 \exp(C_*\Theta)\Bigl(1+p_2^{s-1}\frac{m v}{a}\Bigr)\leq c_*\mathcal R ,
\ee
then, for sufficiently large $L$, one has $|H_b(x_*)|\geq d_b/2$ at every entrance. With $\tau_h=1$ the radii of~\eqref{eq:lamantin-affine} satisfy $2q_2\leq R_{\rm in}$ and both estimates in~\eqref{eq:lamantin-quadratic}. More precisely, for the solution one has
\bel{eq:lamantin-sum-positive}
 \sum_{h=2}^{m-1}\frac{\Phi_s(x_h)U_h^{\geq2}(2q_{h+1})}{2\nu_h q_h}
 \lesssim \frac{\mathcal R\,m v}{a B_L^2}+D^{-1/10}
 \lesssim \frac{1}{L p_2^{s-1}}+D^{-1/10}.
\ee
In particular the bound~\eqref{eq:st-log-wall-conclusion} holds for the spatial derivative of the last active coefficient, including at the entrance to an unfinished reflection.
\end{proposition}

\begin{proof}
\noindent{\bf 1.} \emph{Positive orders of the initial list.}
We use Lemma~\ref{lem:lamantin-frame-start}. For all earlier entrances the first derivative estimate~\eqref{eq:three-block-jets} and the free amplitude bound give $|\ehat C_i|\lesssim (2+l_i)^{1/2}\ell^C$. Thus~\eqref{eq:three-frame-derivative} gives $|\ehat P|\lesssim\ell^C$. We may therefore apply the first derivative estimate~\eqref{eq:lamantin-all-first} and Lemma~\ref{lem:lamantin-ends}. Write $\Pi=\exp(C_*\Theta)$. Since $a\gtrsim1$ and the times are comparable, $a\lesssim\ell^C$, $v\lesssim1$ and $m\lesssim\ell^{\beta/2}$. The last bound is the logarithmic count on a fixed number of dyadic intervals. In particular $m=o(\ell^s)$.

For the source~\eqref{eq:st-log-signed-input}, the velocity difference in the term with $E_1$ is the sum of the $u_i$ before $b$ up to rapidly decreasing errors. We estimate its positive orders after differentiation. At $R_{\rm in}$, through $p_2$, we have
\bel{eq:lamantin-source-orders}
 |E_1u_i|_+\lesssim\mathcal R\,v/B_L^2+D^{-1/9},\qquad
 \|(\mathcal U_{b1})_{b>1}\|\lesssim D^{-1/2}.
\ee
Indeed, the second derivative in~\eqref{eq:lamantin-second-shape} for $j=3$ costs $O(\sqrt D\,v/B_L^2+D^{1/6}\ell^C)$. The orders starting at three in $\vb$ cost at most $C\ell^C R_{\rm in}^2\sqrt D/L$ after one shift, as in~\eqref{eq:lamantin-high-velocity}. The positive orders of $P$ cost $O(D^{-1/8})$. These estimates prove the first bound. For the second, the value costs $O(v/\sqrt D)$ by the alternating sum. The first derivatives cost $O(B_L^{-1}+D^{-1/6}\ell^C)$ before weighting. The higher orders are bounded by~\eqref{eq:lamantin-high-frame}. Here $\mathcal R/B_L\lesssim L^{-1/2}$. The same bounds apply to a list ending at any earlier entrance.

The derivative of $G_1$ at $R_{\rm in}$ costs $C/R_{\rm in}$ by restriction from $2R_{\rm in}$. Thus the positive sum of the source is at most $C(a+m\mathcal R v/B_L^2+1)\lesssim a$ by~\eqref{eq:lamantin-signed-test}. The minimum in~\eqref{eq:st-log-first} is at most $Ca$ for any list ending at $b\geq3$. Indeed the first transfer gives $H_2=H_1+O(1)$ by~\eqref{eq:st-log-traces} and the preceding estimates. The first active coefficient is protected up to $l_2$ with rapidly decreasing error, so the minimum of the squares of the first two active values is at most $|H_2|$ up to that error. We conclude that $M\lesssim a$ for these lists.

\vskip.2cm
\noindent{\bf 2.} \emph{The cost up to a candidate entrance.}
Take any $b\leq m$ and assume $|H_h|\geq d_h/2$ for $2\leq h<b$. We need no such hypothesis at $b$. For $b=2$ the sums over changes are empty. For $b\geq3$ the bound on $M$ uses just the first two active values, and no product at $b$ is inverted. For these $h$ the numbers $\Phi_s(M/\nu_h)$ and $\Psi_s(M/\nu_h)$ are bounded. This proves the first estimate in~\eqref{eq:lamantin-quadratic} for the list through $b$. We use the original orders $p_h$ throughout, increasing the terminal order by $2(m-b)$ when testing a shorter list. These orders remain bounded by $C\ell^{1+\beta/2}$.

To leave room for a derivative of the product, we first run~\eqref{eq:lamantin-affine} with the larger terminal radius $q_b=c_2 R_{\rm in}/\Pi$, where $c_2>0$ is fixed and small. It is at least $D^{-1/2}$ if $c_*\leq c_2$. With $\tau_h=1$ the recurrence is affine. By~\eqref{eq:lamantin-all-first} the product of its linear factors is bounded by
\begin{equation*}
 \exp\Bigl(C\sum_{h=2}^{b-1}\frac{B_L^{-1}+D^{-1/6}\ell^C}{d_h}\Bigr)
 \leq 2\Pi
\end{equation*}
for $C_*$ large enough. The additive terms in the recurrence for $Q_h$ have sum at most $C p_2^{s-1}m v/a$. Consequently $2q_2\leq R_{\rm in}$ by choosing first $c_2$ and then $c_*$ sufficiently small.

We check the second estimate at these radii. For $r=2q_{h+1}$, the two parities and~\eqref{eq:lamantin-second-shape} give
\bel{eq:lamantin-high-small}
 U_h^{\geq2}(r)\lesssim r^2\sqrt D\,v/B_L^2+D^{-1/2-1/9}.
\ee
For clarity, we first take the terms in which no derivative falls on $P$. The second derivative uses the endpoint maximum for the third component in Lemma~\ref{lem:lamantin-ends}. Its remainder costs $O(r^2 D^{1/6}\ell^C)$. The higher derivatives of the velocity cost $O(r^3\sqrt D\,\ell^C/L)$ by~\eqref{eq:lamantin-high-velocity} and its proof. For the other terms the entire velocity difference costs $O(D^{-1/2})$ and the positive sum of the frame costs $O(D^{-1/8})$. These estimates give~\eqref{eq:lamantin-high-small} without a factor $m$ in the leading term.

Since $q_{h+1}^2/q_h\leq R_{\rm in}$ and $q_h\geq D^{-1/2}$, summation yields the first bound of~\eqref{eq:lamantin-sum-positive} up to $b-1$. The second follows from $m v/a\leq c_*\mathcal R/p_2^{s-1}$ and $\mathcal R^2/B_L^2\lesssim L^{-1}$. Both comparisons hold also with the original terminal radius, by the same upper and lower bounds on the radii.

\vskip.2cm
\noindent{\bf 3.} \emph{Closing the estimate for the product.}
The proof of Proposition~\ref{prop:lamantin-radius-check} applies with the larger terminal radius, since it is in the range~\eqref{eq:st-log-wall-data}. Steps~{\bf 2} and~{\bf 3} of Proposition~\ref{prop:st-log-wall} then give positive sums of $H_h$ bounded by $M$ at radii at least $c_2 R_{\rm in}/\Pi$ for $2\leq h<b$. In particular
\begin{equation*}
 |\ehat\log|H_h|(x_*)|\lesssim\Pi/R_{\rm in}\qquad(2\leq h<b).
\end{equation*}
Only the products strictly before $b$ are inverted. In the signed identity~\eqref{eq:st-log-paired} with the actual products as in Proposition~\ref{prop:st-log-wall}, the coefficients of these derivatives and of $\ehat G_1$ are bounded by $C v/\sqrt D$ by pairing the speeds. The algebraic terms and changes of frame cost $D^{-1/2+o(1)}$ in total by the same transfer proof. Hence
\bel{eq:lamantin-signed-close}
 \Bigl|H_b-H_1-\frac12\sum_{i=1}^{b-1}E_1u_i\Bigr|
 \lesssim \frac{\Pi m v}{\mathcal R}+D^{-1/2+o(1)}
 \lesssim \frac{c_* a}{p_2^{s-1}}+D^{-1/2+o(1)} .
\ee
For $b=2$ this follows directly from the first transfer, with the sum of logarithmic derivatives of products empty. Taking $c_*$ sufficiently small and $L$ sufficiently large makes the error at most $\delta_0 a/2$. This gives $|H_b|\geq d_b/2$ and completes the induction. Step~{\bf 2} with $b=m$ and the original terminal radius proves~\eqref{eq:lamantin-sum-positive}. Proposition~\ref{prop:lamantin-radius-check} gives the last conclusion.
\end{proof}

\paragraph{Two ways of checking the test.}
Under the other hypotheses of Proposition~\ref{prop:lamantin-signed-window}, a sufficient restriction on the time alone is
\begin{equation*}
 (\log D)^{s(1+\beta/2)-1}\leq c\sqrt L
\end{equation*}
with $c>0$ small enough. Indeed $m\lesssim\ell^{\beta/2}$ and $B_L\geq L$. The first derivative estimate gives $|d_b-a|\lesssim m/B_L+D^{-1/6}\ell^C=o(1)$ uniformly in $b$, whence $\Theta=o(1)$. Also $p_2^{s-1}m v/a\lesssim\ell^{s(1+\beta/2)-1}$. Since $\beta/2<s(1+\beta/2)-1<4+2\beta$, both terms in the minimum in~\eqref{eq:lamantin-entry-radius} suffice for~\eqref{eq:lamantin-signed-test}.

For longer times we can use the signs in~\eqref{eq:lamantin-prediction}. By Lemma~\ref{lem:st-log-actual}, $E_1u_i$ is affine in $i$ up to rapidly decreasing errors. Thus the signed expression inside $d_b$ is quadratic in $b-1$ to the same accuracy. In particular, if $E_1u_1$ and $E_1u_{m-1}$ both have the sign of $H_1$ and have modulus at least $c/B_L$, then
\begin{equation*}
 d_b\geq a+c'(b-1)/B_L,\qquad
 \Theta\lesssim\log\bigl(1+m/(aB_L)\bigr).
\end{equation*}
In this case the exponential in~\eqref{eq:lamantin-signed-test} costs at most a fixed power of $1+m/(aB_L)$. We still need to compare this power times $1+p_2^{s-1}m v/a$ with $c_*\mathcal R$.

\paragraph{Returning to the two coefficients separately.}
We now use the signs a second time to estimate the change of $\log|S/T|$. Together with the bound for $H$ this gives the size of each coefficient at every entrance.

\begin{corollary}[The ratio of the two coefficients on the same interval]\label{cor:lamantin-signed-logs}
Under the hypotheses of Proposition~\ref{prop:lamantin-signed-window}, increasing $C_*$ and decreasing $c_*$ in~\eqref{eq:lamantin-signed-test} if necessary, one has for every $1\leq b\leq m$
\bse
\bel{eq:lamantin-ratio-small}
 \Bigl|\log\Bigl|\frac{S(l_b)T(l_1)}{T(l_b)S(l_1)}\Bigr|\Bigr|
 \lesssim \frac{1+\Theta}{a B_L}+\frac{c_*}{p_2^{s-1}}+D^{-1/12}.
\ee
Consequently at $x_*$ one has
\bel{eq:lamantin-factor-scale}
 \frac{|S(l_b)|}{|S(l_1)|}\asymp
 \frac{|T(l_b)|}{|T(l_1)|}\asymp \sqrt{d_b/a}.
\ee
\ese
\end{corollary}

\begin{proof}
\noindent{\bf 1.} \emph{The positive orders at two consecutive entrances.}
Write $C_0$ for the constant in the exponential used in the preceding proof, and $\Pi_0=\exp(C_0\Theta)$. We now impose~\eqref{eq:lamantin-signed-test} with $C_*>C_0$. By~\eqref{eq:lamantin-signed-close}, $|H_i|\asymp d_i$ for all $i$. The signed expressions inside $d_i$ change by $O(B_L^{-1}+D^{-1/6}\ell^C)$ per step. Since $d_i\geq\delta_0a$, the products have a common sign at the center and $d_i\asymp d_{i+1}$. On restricting the radii of Step~{\bf 3} of the preceding proof to $r_2=c_3 R_{\rm in}/\Pi_0$, the positive orders of $H_i$ through $p_i$ are at most $C c_3 a$, also for $i=1,m$. Choose $c_3$ sufficiently small. For $0\leq t\leq1$ the inverse of $(1-t)H_i+tH_{i+1}$ then has full norm at most $C/d_i$ at $r_2$ through $p_{i+1}$ by geometric expansion.

Use $G_i=\log|C_{A_i}(l_i)|$ and denote by $\eta_i$ the change of this active logarithm up to $l_{i+1}$, as in~\eqref{eq:st-log-wall-change}. The changes $\eta_i$ are rapidly decreasing on this alternation. By the same identity and integration of the logarithmic derivative on the segment between the products, we have for $2\leq i<m$
\bel{eq:lamantin-log-segment}
 G_{i+1}-G_{i-1}
 =\int_0^1\frac{H_{i+1}-H_i}{(1-t)H_i+tH_{i+1}}\,dt
   +\eta_{i-1}-\eta_i .
\ee
All expansions here concern finite lists of derivatives at the center. In particular they do not require a sign assumption on the inactive coefficient inside a bounce.

\vskip.2cm
\noindent{\bf 2.} \emph{One derivative on the active logarithm.}
Put $\gamma_i=(B_L^{-1}+D^{-1/10})/d_i$, so $\sum_{i<m}\gamma_i\lesssim 1+\Theta$. For $r<R\leq r_2$ set $N_i(R)=|G_i|_{R,p_i,+}$. Using~\eqref{eq:lamantin-log-segment} and the transfer for the product we obtain
\bel{eq:lamantin-individual-shift}
\begin{aligned}
 N_{i+1}(r)\leq{}& N_{i-1}(r)+C\gamma_i\\
 &+C\Bigl(\frac{p_2^{s-1}v}{\sqrt D\,d_i}+r\gamma_i\Bigr)
        \frac{N_i(R)-N_i(r)}{R-r}.
\end{aligned}
\ee
Indeed $2(H_{i+1}-H_i)=E_1u_i-u_i E_1G_i$ up to $D^{-1/2+o(1)}$ in the required norm by Step~{\bf 3} of Proposition~\ref{prop:st-log-wall}. The first term divided by the interpolated product costs $C\gamma_i$ by~\eqref{eq:lamantin-source-orders}, the first derivative estimate and $\mathcal R/B_L\lesssim L^{-1/2}$. The errors are absorbed since $d_i\lesssim\ell^C$. In the second term the multiplier of $\ehat G_i$ has value bounded by $Cv/(\sqrt D\,d_i)$ and positive sum bounded by $C(v/(\sqrt D\,d_i)+r\gamma_i)$. For this last bound, restrict the positive orders of $u_i$ to $r$ using the bounds on its first and second derivatives and the estimate for the higher orders in the preceding proof. The frame and the inverse of the interpolated product cost at most $C$ and $C/d_i$, respectively. By Steps~{\bf 1} and~{\bf 2} of Lemma~\ref{lem:st-log-pair-radius}, the factor $p_2^{s-1}$ is needed only for the value of the multiplier. This proves~\eqref{eq:lamantin-individual-shift}.

For a fixed $C_4$ larger than the constant in this estimate choose
\begin{equation*}
 r_{i+1}=\frac{r_i-C_4p_2^{s-1}v/(\sqrt D\,d_i)}{1+C_4\gamma_i}
 \qquad(2\leq i<m).
\end{equation*}
The product of the denominators is bounded by $C\exp(C_5\Theta)$. Multiplying by the partial products of $1+C_4\gamma_i$ bounds the total weighted subtraction by $C\exp(C_5\Theta)p_2^{s-1}m v/(\sqrt D\,a)$, which is at most $r_2/2$. Consequently $r_i\geq cR_{\rm in}\exp(-(C_0+C_5)\Theta)$. Here we use~\eqref{eq:lamantin-signed-test} with $C_*>C_0+C_5+1$ and $c_*$ sufficiently small. At $R=r_i$, $r=r_{i+1}$ we add $N_i(r)$ to both sides of~\eqref{eq:lamantin-individual-shift}. The pair of positive sums increases by at most $C\gamma_i$. The initial pair is bounded by the identity $G_2=\log|H_2|-G_1-\eta_1$. Thus $N_i(r_i)\lesssim 1+\Theta$. Using $1+\Theta\leq\exp(\Theta)$ and~\eqref{eq:lamantin-signed-test}, we obtain
\bel{eq:lamantin-small-log-source}
 \sum_{i<m}\frac{|u_i E_1G_i|}{d_i}
 \lesssim \frac{m v}{a\mathcal R}(1+\Theta)\exp((C_0+C_5)\Theta)
 \lesssim c_* p_2^{1-s}.
\ee
For $i=1$ we used the initial bound of Lemma~\ref{lem:lamantin-frame-start}.

\vskip.2cm
\noindent{\bf 3.} \emph{The alternating sum of the changes of the product.}
Put $f_i=E_1u_i/2$ at the center. From the transfer and~\eqref{eq:lamantin-small-log-source} we obtain
\begin{equation*}
 \sum_{i<m}\frac{|H_{i+1}-H_i|}{d_i}\lesssim1+\Theta,\qquad
 \max_{i<m}|f_i|\lesssim B_L^{-1}+D^{-1/6}\ell^C .
\end{equation*}
In~\eqref{eq:lamantin-log-segment} at order zero, replacing the change of the product by $f_i$ costs in total $O(c_*p_2^{1-s}+D^{-1/3})$. Replacing the interpolated denominator by $H_i$ in the resulting expression costs at most $C\max_i|f_i|(1+\Theta)/a$. By~\eqref{eq:lamantin-compensate} the change of the logarithm of the ratio is therefore given to this accuracy by $\sum_{i<b}\sigma_i f_i/H_i$. This uses the change of $\log|H|$ also at $i=1$, where the integral formula for the product still holds.

The partial sums of $\sigma_i f_i$ are bounded by $C\max_i|f_i|+O_N(D^{-N})$ by the affine progression and the two parities. The total variation of $1/H_i$ is at most $C(1+\Theta)/a$. Summation by parts proves~\eqref{eq:lamantin-ratio-small}. Finally $\Theta\lesssim\log\mathcal R$ by~\eqref{eq:lamantin-signed-test} and $\mathcal R\lesssim\sqrt L$. Exponentiation and $|H_b|\asymp d_b$ give~\eqref{eq:lamantin-factor-scale}.
\end{proof}

\filbreak
\subsection{The signed sum over changes of wall}
\label{subsec:lamantin-changes}

\paragraph{The two ends and the interior of an alternation.}
In~\eqref{eq:lamantin-parities} we fixed the earlier entrance $h$ and varied the later entrance $b$. We now fix $b$ and sum over the changes $h$ in~\eqref{eq:st-log-paired} before taking any norms. The distinction between the two logarithms is important here. In the resulting formula for the product, the derivative of the logarithm of the ratio occurs only at the two ends of an alternation. The derivative of the logarithm of the product occurs throughout its interior.

We first allow intervening visits to wall $3$ and repeated labels, with the numbering of Proposition~\ref{prop:st-log-wall}. As there, $H_i=(ST)(l_i)/4$, $G_i=\log|C_{A_i}(l_i)|$ and $\sigma_i=1,-1$ at walls $1,2$, respectively. We write $E=E_1=\ve_3(l_1)$ and use the velocity components at the fixed times $l_i$. Put
\bel{eq:lamantin-mid-speed}
 c_i\coloneqq\vb^1(l_i),\qquad
 \theta_i\coloneqq\frac{(\vb^1+\vb^2)(l_i)}4,\qquad
 \bar u_i\coloneqq2\sigma_i(c_i-\theta_i).
\ee
At either wall $\bar u_i=u_i-2\theta_i$. On one alternation, $\theta_i$ is constant up to rapidly decreasing errors, and $\bar u_i$ is the arithmetic mean of $u_{i-1}$ and $u_i$ for $i\geq2$, to the same accuracy. We use the formula in~\eqref{eq:lamantin-mid-speed} also at the first entrance.

\begin{lemma}[Summation before differentiation]\label{lem:lamantin-change-sum}
For $2\leq b\leq m$ let $V_{bh}=\sigma_h(c_h-c_b)$ and let $\eta_i$ be the change of the active logarithm defined before~\eqref{eq:st-log-wall-change}. The signed expression in the transfer of the product is
\bel{eq:lamantin-change-functional}
 \mathcal S_b\coloneqq V_{b1}EG_1+
     \sum_{\substack{h\in\mathcal J\\h<b}} V_{bh} E\log|H_h|.
\ee
As an identity of spatial derivatives at $x_*$ one has
\bel{eq:lamantin-change-full}
\begin{aligned}
 2\mathcal S_b={}&\bar u_1 EG_1+
     \sum_{\substack{h\in\mathcal J\\h<b}}\bar u_h E\log|H_h|
       -\sigma_b\sigma_{b-1}\bar u_b EG_{b-1}\\
 &+2\sum_{i=1}^{b-1}\sigma_i(\theta_i-\theta_{i+1})EG_i
   -2\sum_{i=1}^{b-2}\sigma_i(\theta_{i+1}-c_b)E\eta_i .
\end{aligned}
\ee
Only the active logarithms and the products at changes enter this formula.
\end{lemma}

On a passage at either of the first two walls, the changes of $\theta_i$ and of the carried logarithm are rapidly decreasing. Thus, apart from these errors, the last two sums in~\eqref{eq:lamantin-change-full} are supported on the gaps containing wall $3$. There are at most $O_\lambda(1)$ such gaps if $D/\lambda\leq 2+t\leq D$. Indeed, each dyadic interval containing a visit to wall $3$ has bounded count by Step~{\bf 1} of Proposition~\ref{prop:three-count-growth}. The full range $D/\ell^{b_0}\leq2+t\leq D$ costs $O(1+\log\ell)$ such gaps. This count by itself does not estimate the derivatives in those sums.

\begin{proof}
Set $F_1=G_1$, $F_h=\log|H_h|$ at changes and $F_h=0$ at other indices $h\geq2$. By~\eqref{eq:st-log-wall-change} the partial sum of the signed derivatives is
\begin{equation*}
 \sum_{h=1}^i\sigma_h EF_h=\sigma_i EG_i-\sum_{j<i}\sigma_j E\eta_j .
\end{equation*}
In $2V_{bh}$ we separate $\bar u_h$ from $2\sigma_h(\theta_h-c_b)$. For the second part we sum by parts, using the preceding partial sum. The last coefficient is
$2(\theta_{b-1}-c_b)=2(\theta_{b-1}-\theta_b)-\sigma_b\bar u_b$.
For each $E\eta_j$ the differences of $\theta_i$ telescope from $j+1$ to $b-1$, giving the last sum in~\eqref{eq:lamantin-change-full}. All operations precede the application of any ordered spatial derivatives.
\end{proof}

\paragraph{The terms with two derivatives on the multiplier.}
On a single alternation, the last two sums in~\eqref{eq:lamantin-change-full} are rapidly decreasing at any fixed order under the bootstrap bounds. More particularly, the cancellation applies separately to the terms where both derivatives fall on the velocity and the frame. Let $X,Z$ be fixed differentiation fields and let $P^j$ be the $j$-th component of $E$ in the fixed frame. For every fixed $N>0$ we obtain
\bel{eq:lamantin-change-second}
\begin{aligned}
 2\sum_{h=2}^{b-1} XZ(V_{bh}P^j)\,\ehat_j\log|H_h|
 ={}&\sum_{h=2}^{b-1}XZ(\bar u_hP^j)\,\ehat_j\log|H_h|\\
 &+XZ(\bar u_bP^j)\,\ehat_j\bigl(G_{b-1}-(-1)^bG_1\bigr)+O_N(D^{-N}).
\end{aligned}
\ee
Here $j$ is fixed. Indeed $2V_{bh}=\bar u_h-(-1)^{b-h}\bar u_b$ up to the transfer errors. We apply $XZ$ to these multipliers after multiplication by $P^j$, then sum the alternating derivatives of the logarithms by~\eqref{eq:st-log-wall-change}. No commutation of $X,Z$ is needed.

This leaves a term with a definite sign in the operator on a constant list. To see it, freeze the components of $E(x_*)$ to form the fixed field $X$, take $Z=X$ and $j=3$, and replace each $\ehat_3\log|H_h|$ on the left by $1$. Since $P^3=1$, the sum without the factor two is
\bel{eq:lamantin-change-constant}
 \sum_{h=2}^{b-1}X^2V_{bh}
 =\sum_{\substack{2\leq i<b\\ i\ {\rm even}}}X^2u_i+O_N(D^{-N})
 =\frac{G(X\vb,X\vb)(l_1,x_*)}{Y_1}
    \sum_{\substack{2\leq i<b\\i\ {\rm even}}}(l_i-t_0)|u_i|
      +O(D^{1/6}\ell^C).
\ee
The first equality follows by summing $(-1)^{i-h}$ over $2\leq h\leq i$ in~\eqref{eq:lamantin-parities}. The second follows from~\eqref{eq:lamantin-second-shape}. At comparable times, with the preparation of Proposition~\ref{prop:lamantin-direction}, the leading term for $b\geq3$ is comparable to $(b-2)\sqrt D\,v/B_L^2$. The computation tests the multiplier on a constant list. It prescribes no logarithmic derivatives for an Einstein solution.

\paragraph{A common radius for the products at the changes.}
We now estimate the terms in~\eqref{eq:lamantin-change-full} for the Einstein solution. We first obtain a radius at which we can sum over all changes. For this purpose we need only finitely many derivatives at one center. The bounds at the first entrance allow the weights $1/k!$ through these orders. The distinction matters because a derivative then costs a difference of radii without the factor $p_2^{s-1}$ in~\eqref{eq:lamantin-signed-test}.

We keep the orders $p_i=J+2+2(m-i)$ of Proposition~\ref{prop:st-log-wall}. In the rest of this subsection $\|\cdot\|_{r,p}$ denotes the sum over the ordered derivatives in the fixed fields through order $p$ with weights $(r/\sqrt D)^k/k!$, and $|\cdot|_{r,p,+}$ omits order zero. Thus $r$ is a rescaled radius. These finite sums require no analyticity of the solution. We set
\bel{eq:lamantin-change-scale}
 \partial\coloneqq D^{-1/2}E,\qquad
 U_i\coloneqq\sqrt D\,u_i,\qquad \bar U_i\coloneqq\sqrt D\,\bar u_i,\qquad
 h_i\coloneqq H_1(x_*)+\frac12\sum_{j<i}(\partial U_j)(x_*).
\ee
In particular $|h_i|=d_i$ in~\eqref{eq:lamantin-prediction}, $d_1=a$ and $v=|U_1(x_*)|$. We use $\mathcal R$ in~\eqref{eq:lamantin-entry-radius} and $\Theta$ in~\eqref{eq:lamantin-prediction}.

\begin{lemma}[The product and the incoming logarithms at the same radius]\label{lem:lamantin-change-radius}
Let $n=3$, $1<s<2$, $\beta>2$ and $0<\delta_0<1$. Consider the pointed rolling development with the prepared data of Proposition~\ref{prop:lamantin-direction} in the billiard gauge on the balls of Section~\ref{subsec:three-quadratic}. Assume the bootstrap bounds with logarithmic thickness through $m\geq4$ alternating entrances at walls $1,2$ without a passage at wall $3$, with $D=2+l_m$, $L^8\leq 2+l_1$ and $2+l_1\geq D/\lambda$ for fixed $\lambda>1$. Assume the directional count~\eqref{eq:three-direction-count} through $l_1$ only. For fixed $A$ sufficiently large and $c$ sufficiently small suppose that
\bel{eq:lamantin-change-test}
 d_i\geq\delta_0 a\quad(1\leq i\leq m),\qquad
 e^{A\Theta}\Bigl(1+\frac{mv}{a}\Bigr)\leq c\mathcal R .
\ee
For $L$ sufficiently large, at a radius $r_*=c_1\mathcal R e^{-A_1\Theta}$ with fixed $c_1>0$, $0<A_1<A$, one has
\bel{eq:lamantin-change-control}
 r_*\geq 1,\qquad
 \|H_i-h_i\|_{r_*,p_i}\leq\frac{\delta_0 a}{8},\qquad
 |G_i|_{r_*,p_i,+}\leq1\qquad(1\leq i\leq m).
\ee
The constants $c_1,A_1$ can be chosen before $A,c$. In particular the products at the entrances have the sign of $H_1(x_*)$.
\end{lemma}

\begin{proof}
\noindent{\bf 1.} \emph{The estimates at the first entrance.}
Lemma~\ref{lem:lamantin-frame-start} holds with the finite weights just specified at $2\mathcal R$. Indeed in its proof the weights of Part~II are $1/k!$ up to $p_1+2$ at the entrances with $2+l_i\geq\sqrt D$. The restriction by a factor two in the proof of that lemma pays for the derivative of the integral with these weights as well. In particular $a\gtrsim1$, the frame has bounded norm and at $r_1=\varepsilon_0\mathcal R$ we have
\begin{equation*}
 a^{-1}|H_1|_{r_1,p_1,+}+|G_1|_{r_1,p_1,+}\lesssim\varepsilon_0
\end{equation*}
for a fixed small $\varepsilon_0>0$. By~\eqref{eq:three-log-speed}, the comparison of the speeds and the count on comparable times, we have $\ell^{-C}\lesssim v\lesssim1$ and $m\lesssim\ell^{\beta/2}$. The free amplitudes give $a\lesssim\ell^C$.

For $0<r\leq\mathcal R$ we use order $p_1$ for the speeds and $p_1-1$ for their derivatives. With the last list in the first line omitted for $i=m$, we have
\bel{eq:lamantin-change-speeds}
\begin{aligned}
 \|U_i\|_r+\|\bar U_i\|_r+
  \bigl\|\bigl(\sqrt D\,V_{bi}\bigr)_{b>i}\bigr\|_r
     &\lesssim v+r/B_L,\\
 |(\partial U_i)(x_*)|&\lesssim B_L^{-1}+D^{-1/6}\ell^C,\\
 |\partial U_i|_{r,+}&\lesssim \mathcal R v/B_L^2+D^{-1/10}.
\end{aligned}
\ee
Here and below we take the maximum on a list separately for each ordered derivative. The first derivatives of the normal speeds satisfy the estimate in Step~{\bf 1} of Lemma~\ref{lem:lamantin-linear-cost}, by projection on the bounded incoming normals. For the second derivatives use~\eqref{eq:lamantin-second-shape} with $j=3$. The positive sum of $P$ is $O(D^{-1/8})$. Starting at the third velocity derivative, the change from the estimates at order $s_*$ in the proof of~\eqref{eq:three-backward-velocity} costs a bounded factor since $\mathcal R p_1^{s_*-1}/\sqrt D=o(1)$. After one shift this part costs $O(D^{-1/2}\ell^C)$ in the last bound. The common difference of the progression is controlled by its ends. The same is true of the alternating sum by the two parities in~\eqref{eq:lamantin-parities}, applied at every order by Lemma~\ref{lem:st-log-actual}. This proves~\eqref{eq:lamantin-change-speeds}, using $\mathcal R\lesssim B_L$.

\vskip.2cm
\noindent{\bf 2.} \emph{The radii and the errors at each transfer.}
With $M$ fixed large, choose the decreasing radii by
\bel{eq:lamantin-change-radii}
 r_i-r_{i+1}=\frac{M}{d_i}\bigl(v+r_{i+1}/B_L\bigr)
 \qquad(1\leq i<m).
\ee
The product of $1+M/(B_Ld_i)$ is at most $2e^{M\Theta}$, including the first index. Multiplying the recurrence by successive partial products shows that the total subtraction in the resulting expression is at most $C M e^{M\Theta}mv/a$. By~\eqref{eq:lamantin-change-test} it is at most $r_1/2$ if $A\geq M$ and $c$ is small enough. Thus $r_i\geq(\varepsilon_0/4)\mathcal R e^{-M\Theta}$. We may take $A_1=M$, $c_1=\varepsilon_0/4$ and decrease $c$ so that $r_*\geq1$.

For $0<r<R\leq r_1$ and a jet $f$ through order $p$ the product rule and $kr^{k-1}(R-r)\leq R^k-r^k$ give
\bel{eq:lamantin-change-shift}
 \|\partial f\|_{r,p-1}\leq
 C\,\frac{\|f\|_{R,p}-\|f\|_{r,p}}{R-r}.
\ee
The coefficient $P$ of the field is included in $C$. The same difference of norms can use the positive orders alone.

We use the actual products at the entrances and write the identity for one transfer as
\bel{eq:lamantin-change-step}
 2(H_{i+1}-H_i)=\partial U_i-U_i\partial G_i+e_i .
\ee
As long as $|G_j|_{r_j,p_j,+}\leq1$ through $i$, we have $\|e_i\|_{r_{i+1},p_{i+1}}\lesssim D^{-1/3}$. Indeed the active margin and exponentiation give $\|1/C_j\|_{r_j,p_j}\lesssim\ell$. The quotient $u_j/C_j$ costs at most $D^{-1/2}\ell^C$. By the algebraic transfer~\eqref{eq:three-physical-step}, the torsion components entering~\eqref{eq:st-transfer-input} are then bounded by powers of $\ell$ at the successive radii. Every algebraic term in $e_i$ contains a speed. The change from $E_i$ to $E$ and the changes $\eta_j$ of the carried logarithms are rapidly decreasing by Lemma~\ref{lem:st-log-actual}. Its proof applies here since the change to the finite weights costs at most $\exp(C p_1\ell)$, absorbed by the exponential in the switching level. The same argument applies after one derivative, with the two spare orders at a transfer. In particular we may use the actual $H_i$ in place of $C_{i-1}C_i$ for $i\geq2$. No exit at $m$ is used.

\vskip.2cm
\noindent{\bf 3.} \emph{The product up to a candidate entrance.}
We control the full norm of $H_i-h_i$, including its value. Put $B_{bi}=\sum_{j=i}^{b-1}(-1)^{j-i}U_j$. This differs from $\sqrt D\,V_{bi}$ by a rapidly decreasing error. Inserting the identity for $G_j$ in~\eqref{eq:lamantin-change-step} gives
\bel{eq:lamantin-change-list}
\begin{aligned}
 H_b-h_b={}& H_1-h_1+\frac12\sum_{j<b}\bigl(\partial U_j-(\partial U_j)(x_*)\bigr)
             -\frac12 B_{b1}\partial G_1\\
 &-\frac12\sum_{2\leq j<b} B_{bj}\partial\log|H_j|
             +\frac12\sum_{j<b} e_{bj}.
\end{aligned}
\ee
Here $e_{bj}=e_j+B_{b,j+1}\partial\eta_j$, with $B_{bb}=0$, since the sign of $\eta_j$ at $j+1$ is negative. The error at insertion costs $O(D^{-1/3})$ uniformly in the list norm. The estimate follows from the preceding step and~\eqref{eq:lamantin-change-speeds}.

At stage $i\geq2$ keep the first line for all $b\geq i$, and in the second line keep only $j<i$. Denote the norm of this list at $r$ through $p_i$ by $N_i(r)$. Its entry at $b=i$ is $H_i-h_i$. Initially, by~\eqref{eq:lamantin-change-speeds} and restriction from $2\mathcal R$,
\begin{equation*}
 N_2(r_2)\lesssim
 \varepsilon_0 a+m(\mathcal R v/B_L^2+D^{-1/10})
       +v/\mathcal R+B_L^{-1}+D^{-1/3}.
\end{equation*}
The second term divided by $a$ tends to zero since $mv/a\leq c\mathcal R$ and $\mathcal R^2/B_L^2\lesssim L^{-1}$. Thus $N_2(r_2)\leq\varepsilon a/2$ for a fixed sufficiently small $\varepsilon<\delta_0/8$, by choosing $\varepsilon_0$ small and $L$ large.

Suppose $N_i(r_i)\leq\varepsilon a$. The geometric series gives $\|1/H_i\|_{r_i,p_i}\leq2/d_i$. By~\eqref{eq:lamantin-change-shift}, the new logarithmic term costs at most
\begin{equation*}
 \frac{C(v+r_{i+1}/B_L)}{d_i(r_i-r_{i+1})}
 \bigl(N_i(r_i)-N_i(r_{i+1})\bigr).
\end{equation*}
The difference for the entry at $i$ is dominated by that for the list, derivative by derivative. Taking $M$ large in~\eqref{eq:lamantin-change-radii} gives $N_{i+1}(r_{i+1})\leq N_i(r_i)+CD^{-1/3}$ whenever the logarithms through $i$ satisfy the bound in Step~{\bf 2}. The errors sum to $o(1)$.

\vskip.2cm
\noindent{\bf 4.} \emph{The individual logarithms.}
Consecutive $h_i$ have the same sign and $d_i\asymp d_{i+1}$ since $|h_{i+1}-h_i|\lesssim B_L^{-1}+D^{-1/6}\ell^C$ and $d_i\geq\delta_0a$. We use a second consequence of the affine velocity law,
\bel{eq:lamantin-change-variation}
 \sum_{i<m}\frac{a|h_{i+1}-h_i|}{d_i^2}\lesssim1 .
\ee
Indeed the increments are affine in $i$ up to rapidly decreasing errors. Removing those errors changes the sum by $o(1)$ and preserves the lower bound with $\delta_0/2$. The resulting sequence is monotone on at most two intervals. On each interval the sum is bounded by a constant times the variation of $a/|h_i|$.

Put $Z_i(r)=|G_{i-1}|_{r,p_{i-1},+}+|G_i|_{r,p_i,+}$ for $i\geq2$. The identity $G_2=\log|H_2|-G_1-\eta_1$ gives $Z_2(r_2)\lesssim\varepsilon+\varepsilon_0$. On this alternation $G_{i+1}-G_{i-1}=\log|H_{i+1}|-\log|H_i|+\eta_{i-1}-\eta_i$, so it suffices to estimate the change of the logarithm of the product and the two errors. Given the bounds through $i$, Step~{\bf 3} first controls $H_{i+1}$. Set $R=r_i$, $r=r_{i+1}$. In the integral in~\eqref{eq:lamantin-log-segment} the inverse of the interpolated product has norm at most $C/d_i$ and positive sum at most $C\varepsilon a/d_i^2$. Separate $h_{i+1}-h_i$ in the numerator and apply~\eqref{eq:lamantin-change-step} to the remainder. By~\eqref{eq:lamantin-change-shift} this gives
\bel{eq:lamantin-change-log-cost}
\begin{aligned}
 Z_{i+1}(r)\leq{}& Z_i(r)+\frac{C(v+r/B_L)}{d_i(R-r)}
                      \bigl(Z_i(R)-Z_i(r)\bigr)\\
 &+\frac{C}{d_i}\bigl(\mathcal R v/B_L^2+D^{-1/10}\bigr)
          +C\varepsilon\,\frac{a|h_{i+1}-h_i|}{d_i^2}.
\end{aligned}
\ee
The coefficient of the difference is at most one by the same choice of $M$. The last two terms sum to $o(1)+O(\varepsilon)$ by the initial estimate of Step~{\bf 3} and~\eqref{eq:lamantin-change-variation}. Choosing $\varepsilon$ sufficiently small closes the joint induction. Restriction to $r_*$ proves~\eqref{eq:lamantin-change-control}.
\end{proof}

\paragraph{A recurrence for the product alone.}
The identity~\eqref{eq:lamantin-change-full} suggests dropping just the two end terms and keeping the signed contribution of the interior. Starting with the spatial derivatives of $H_1$, the velocities and the field $E$ frozen at the first entrance, we define a scalar sequence of jets by
\bel{eq:lamantin-scalar-transfer}
\begin{aligned}
 H_1^\circ&\coloneqq H_1,\qquad
 H_2^\circ\coloneqq H_1+\frac12\partial U_1,\\
 H_{i+1}^\circ&\coloneqq H_i^\circ+\frac12\partial U_i
             -\frac14\bar U_i\,\partial\log|H_i^\circ|
             \qquad(2\leq i<m).
\end{aligned}
\ee
The first step contains no logarithm. At every later step we use the quotient $\partial H_i^\circ/H_i^\circ$ in the algebra of the derivatives at the center. In particular we need neither $S/T$ at entry nor its derivatives to compute this sequence. The following comparison estimates the effect of this omission, including its propagation through the logarithm in~\eqref{eq:lamantin-scalar-transfer}.

\begin{proposition}[The scalar recurrence and the Einstein product]\label{prop:lamantin-scalar-transfer}
Under the hypotheses of Lemma~\ref{lem:lamantin-change-radius} for the pointed development in dimension $3$, take $A$ sufficiently large and $c$ sufficiently small in~\eqref{eq:lamantin-change-test}. The recurrence~\eqref{eq:lamantin-scalar-transfer} is well defined through $p_i$ at every entrance. For some fixed $c_2>0$ and $A_1<A_2<A$ one has, with $r_{**}=c_2\mathcal R e^{-A_2\Theta}\geq1$,
\bel{eq:lamantin-scalar-comparison}
 \max_{1\leq b\leq m}\frac{\|H_b-H_b^\circ\|_{r_{**},p_b}}{a}
 \lesssim\frac{v}{a r_*}+\frac1{aB_L}+D^{-1/4}
 \lesssim\frac1m+\frac1{a B_L}.
\ee
In particular $|H_b^\circ(x_*)|\asymp d_b$. The constant in the first inequality is independent of the number of changes.
\end{proposition}

\begin{proof}
\noindent{\bf 1.} \emph{The two end terms.}
For each $2\leq b\leq m$ the exact product at entry satisfies
\bel{eq:lamantin-scalar-ends}
\begin{aligned}
 H_b&=H_1+\frac12\sum_{j<b}\partial U_j
       -\frac14\sum_{2\leq j<b}\bar U_j\partial\log|H_j|+F_b,\\
 F_b&=-\frac14\bigl(\bar U_1\partial G_1+\bar U_b\partial G_{b-1}\bigr)+\mathcal E_b .
\end{aligned}
\ee
Here $\|\mathcal E_b\|_{r_*/2,p_b}\lesssim D^{-1/4}$. Indeed summing~\eqref{eq:lamantin-change-step} gives a sum of $U_i\partial G_i$. By~\eqref{eq:lamantin-change-full}, or directly by $2U_i=\bar U_i+\bar U_{i+1}$ up to rapidly decreasing errors, this sum equals
\begin{equation*}
 \frac12\Bigl(\bar U_1\partial G_1+
     \sum_{2\leq j<b}\bar U_j\partial\log|H_j|+
       \bar U_b\partial G_{b-1}\Bigr)
\end{equation*}
to the same accuracy. In fact $G_{j-1}+G_j=\log|H_j|-\eta_{j-1}$. The error estimate now follows from Step~{\bf 2} of Lemma~\ref{lem:lamantin-change-radius} after summing at most $\ell^C$ terms. For $b=2$ both end terms contain $G_1$, as required by the original first step.

By~\eqref{eq:lamantin-change-control} and~\eqref{eq:lamantin-change-shift} the derivatives $\partial G_1$ and $\partial G_{b-1}$ cost at most $C/r_*$ at $r_*/2$ through $p_b$. Thus
\bel{eq:lamantin-scalar-source}
 \bigl\|(F_b)_{2\leq b\leq m}\bigr\|_{r_*/16}
 \lesssim v/r_*+B_L^{-1}+D^{-1/4}.
\ee
The list uses order $p_b$ at $b$, setting unavailable derivatives to zero for the maximum. To pass from the individual bounds to this list, at order $k$ we count at most $3^k$ ordered derivatives and gain $8^{-k}$ by restriction. In particular taking the maximum over $b$ costs no factor $m$.

\vskip.2cm
\noindent{\bf 2.} \emph{Stability of the scalar recurrence.}
Take $s_2=r_*/16$ and choose decreasing radii $s_i$ for $2\leq i\leq m$ by
\begin{equation*}
 s_i-s_{i+1}=\frac{M'}{d_i}(v+s_{i+1}/B_L)\qquad(2\leq i<m).
\end{equation*}
The argument for~\eqref{eq:lamantin-change-radii} gives $s_i\geq r_{**}$ with $A_2=A_1+M'$ and $c_2=c_1/64$, for fixed $M'$ large and then $A>A_2$ and $c$ small enough. In particular the sum of the right-hand sides is at most $s_2$.

For $b\geq i$, form the list
\begin{equation*}
 D_{b,i}=F_b-\frac14\sum_{2\leq j<i}
       \bar U_j\,\partial\bigl(\log|H_j|-\log|H_j^\circ|\bigr).
\end{equation*}
Let $T_i(s)$ be its norm at $s$, with the convention in~\eqref{eq:lamantin-scalar-source}. Subtraction gives $D_{i,i}=H_i-H_i^\circ$ through $p_i$. If $T_i(s_i)\leq\delta_0a/4$, then~\eqref{eq:lamantin-change-control} gives $\|1/H_i^\circ\|_{s_i,p_i}\leq2/d_i$. In particular the next step is defined. The exact difference of the logarithmic derivatives is
\bel{eq:lamantin-scalar-difference}
 \partial\bigl(\log|H_i|-\log|H_i^\circ|\bigr)
 =\frac{\partial D_{i,i}}{H_i^\circ}
   -\frac{D_{i,i}}{H_i^\circ}\,\partial\log|H_i| .
\ee
The first term costs a radius difference. The second uses the actual product, already bounded at the larger radius $r_*$. In fact $\|\partial\log|H_i|\|_{s_i,p_i-1}\lesssim1/r_*$ by~\eqref{eq:lamantin-change-control}. Hence, with $s'=s_{i+1}$, the product rule and~\eqref{eq:lamantin-change-shift} give
\begin{equation*}
 T_{i+1}(s')\leq T_i(s')+
 \frac{C(v+s'/B_L)}{d_i}
 \Bigl(\frac{T_i(s_i)-T_i(s')}{s_i-s'}+\frac{T_i(s_i)}{r_*}\Bigr).
\end{equation*}
The difference for the entry at $i$ is dominated by that for the list through the same orders. Indeed the set of available derivatives is fixed while the radius varies. In the update for $b>i$ we use $p_b\leq p_i-2$.

For $M'$ large enough we obtain $T_{i+1}(s_{i+1})\leq (1+C(s_i-s_{i+1})/r_*)T_i(s_i)$. The product of these factors is at most $\exp(Cs_2/r_*)$. Thus~\eqref{eq:lamantin-scalar-source} controls every $T_i(s_i)$, and the bound is smaller than $\delta_0 a/4$ for $L$ large and $c$ small. Here $v/(ar_*)\leq c/(c_1m)$ by~\eqref{eq:lamantin-change-test}. This closes the induction and proves~\eqref{eq:lamantin-scalar-comparison}, since $m\lesssim\ell^{\beta/2}$.
\end{proof}

\paragraph{The logarithm of the ratio.}
We now use the signs a second time. Write $\Lambda_i=\log|H_i|$ and $R_i=\log|S(l_i)/T(l_i)|$ at the entrances, so $2G_i=\Lambda_i-\sigma_i R_i$. Once the product in~\eqref{eq:lamantin-scalar-transfer} is known, the remaining evolution to leading order is linear in the logarithm of the ratio. Define
\bel{eq:lamantin-ratio-transport}
 R_1^\circ\coloneqq R_1,\qquad
 R_{i+1}^\circ\coloneqq R_i^\circ+
               \frac{U_i}{4H_i^\circ}\,\partial R_i^\circ
 \qquad(1\leq i<m).
\ee
The sign of this transport is opposite to the sign of the logarithmic derivative in~\eqref{eq:lamantin-scalar-transfer}. We keep the original velocity $U_i$ in~\eqref{eq:lamantin-ratio-transport}.

\begin{proposition}[Transport of the logarithm of the ratio]\label{prop:lamantin-ratio-transport}
In the pointed development of Proposition~\ref{prop:lamantin-scalar-transfer} in dimension $3$, take the same assumptions on the data, the alternation and the signed sums~\eqref{eq:lamantin-change-test}. Increasing $A$ and decreasing $c$ there if necessary, one has, for fixed $c_3>0$ and $A_2<A_3<A$,
\bel{eq:lamantin-ratio-error}
 r_\circ=c_3\mathcal R e^{-A_3\Theta}\geq1,\qquad
 \max_{1\leq b\leq m}\|R_b-R_b^\circ\|_{r_\circ,p_b}
       \lesssim \frac{v}{a r_*}+\frac1{aB_L}.
\ee
Thus the inhomogeneous terms in the equation for the ratio satisfy the same upper bound as one increment at the indicated scale. The transport of the initial spatial derivatives is included in $R_b^\circ$.
\end{proposition}

\begin{proof}
\noindent{\bf 1.} \emph{The two signs in one step.}
Put $\epsilon=v/r_*+1/B_L$. We first show that
\bel{eq:lamantin-ratio-square}
 a\epsilon\sum_{i<m}d_i^{-2}\lesssim1 .
\ee
For $v/r_*$ this follows from $d_i\geq\delta_0a$ and $mv/(ar_*)\lesssim1$. For the other term use the angular projection~\eqref{eq:three-speed-angle} at each entrance with the components of $E(x_*)$ frozen. This pointwise calculation needs only the transport of the pairings, the constraint and the longitudinal estimate. The angular norm in this direction is comparable to $B_L^{-1}$ by Proposition~\ref{prop:lamantin-direction} and the protection of $E$ on the alternation. Since $\rho(l_i)|u_i|\lesssim v$, the projection gives
\begin{equation*}
 B_L^{-1}\lesssim |h_{i+1}-h_i|+v/B_L+D^{-1/4}
              \lesssim |h_{i+1}-h_i|+v/r_* .
\end{equation*}
Here we used $r_*\lesssim\sqrt L$, $r_*\lesssim\ell^C$ and $v\gtrsim\ell^{-C}$. Summing with weight $a/d_i^2$ and using~\eqref{eq:lamantin-change-variation} proves~\eqref{eq:lamantin-ratio-square}.

The carried logarithm gives $R_{i+1}-R_i=\sigma_i(\Lambda_{i+1}-\Lambda_i-2\eta_i)$. Using $2G_i=\Lambda_i-\sigma_i R_i$ in~\eqref{eq:lamantin-change-step}, we obtain
\bse
\bel{eq:lamantin-ratio-residual}
 R_{i+1}-R_i=\frac{U_i}{4H_i^\circ}\partial R_i
                      +\sigma_i Z_i+\mathcal B_i,\qquad
 Z_i\coloneqq\frac{\partial U_i}{2H_i}
                      -\frac{U_i}{4H_i}\partial \Lambda_i .
\ee
At $r_{**}/2$, through order $p_{i+1}$, the bounds are
\bel{eq:lamantin-ratio-residual-cost}
 \|Z_i\|\lesssim\epsilon/d_i,\qquad
 \|\mathcal B_i\|\lesssim\epsilon^2/d_i^2+D^{-1/4}.
\ee
\ese
Indeed at radius $r_*/2$ we have $\|\partial \Lambda_i\|+\|\partial R_i\|\lesssim1/r_*$ and $\|H_{i+1}-H_i\|\lesssim\epsilon$ by~\eqref{eq:lamantin-change-control}, \eqref{eq:lamantin-change-speeds} and~\eqref{eq:lamantin-change-step}. We used $r_*\leq\mathcal R\lesssim\sqrt L$ to bound $\mathcal R v/B_L^2$ by $C v/r_*$. Expanding the logarithm of $1+(H_{i+1}-H_i)/H_i$ gives a remainder of norm at most $C\epsilon^2/d_i^2$. The transport term has a plus sign because the sign in $2G_i$ is multiplied by $-\sigma_i$. Replacing $1/H_i$ by $1/H_i^\circ$ in this term costs at most $C\epsilon^2/d_i^2$ by~\eqref{eq:lamantin-scalar-comparison}. The remaining errors from the transfer and the carried logarithm are covered by $D^{-1/4}$.

\vskip.2cm
\noindent{\bf 2.} \emph{Variation of the alternating term.}
At the same radius through $p_{i+2}$ we claim that
\bel{eq:lamantin-ratio-slow}
 \|Z_{i+1}-Z_i\|
 \lesssim\frac{\epsilon}{m d_i}+\frac{\epsilon^2}{d_i^2}
 \qquad(1\leq i\leq m-2).
\ee
To see this, the affine velocity law and the bounds at its ends give $\|U_{i+1}-U_i\|\lesssim(v+r_*/B_L)/m$ and $\|\partial U_{i+1}-\partial U_i\|\lesssim\epsilon/m$. Also $\|1/H_{i+1}-1/H_i\|\lesssim\epsilon/d_i^2$. Finally $\|\Lambda_{i+1}-\Lambda_i\|\lesssim\epsilon/d_i$ at $r_*/2$ through $p_{i+1}$. Restricting to $r_*/4$ before comparison with $r_{**}/2$ gives $\|\partial(\Lambda_{i+1}-\Lambda_i)\|\lesssim\epsilon/(r_*d_i)$. Substitution in the two products defining $Z_i$ proves the claim.

The partial sums of $\sigma_i$ have modulus at most one. Taking the sum in~\eqref{eq:lamantin-ratio-residual} before its norm and using summation by parts, we obtain
\bel{eq:lamantin-ratio-signed}
 \max_{2\leq b\leq m}
 \Bigl\|\sum_{i<b}(\sigma_i Z_i+\mathcal B_i)\Bigr\|_{r_{**}/2,p_b}
 \lesssim\frac{\epsilon}{a}+\sum_{i<m}\frac{\epsilon^2}{d_i^2}
 \lesssim\frac{\epsilon}{a}.
\ee
Indeed $p_b\leq p_{i+2}$ in every difference occurring in that partial sum. The second inequality is~\eqref{eq:lamantin-ratio-square}. The errors of size $D^{-1/4}$ summed over all passages are smaller than $\epsilon/a$.

\vskip.2cm
\noindent{\bf 3.} \emph{Propagation of the signed error.}
Write $F_b$ for the sum in~\eqref{eq:lamantin-ratio-signed}, with $F_1=0$. Starting at $s_1=r_{**}/16$ we use the recurrence of Step~{\bf 2} of Proposition~\ref{prop:lamantin-scalar-transfer} from $i=1$, with a sufficiently large fixed multiplier. Taking $A$ large and $c$ small as before yields $s_i\geq r_\circ$. At stage $i$ we use the list
\begin{equation*}
 F_b+\sum_{j<i}\frac{U_j}{4H_j^\circ}\,
                 \partial(R_j-R_j^\circ),\qquad i\leq b\leq m .
\end{equation*}
Its entry at $b=i$ is $R_i-R_i^\circ$. By the restriction used in~\eqref{eq:lamantin-scalar-source}, the initial list norm is at most $C\epsilon/a$. At radius $s_{i+1}$ the coefficient of the new derivative has norm at most $C(v+s_{i+1}/B_L)/d_i$. By~\eqref{eq:lamantin-change-shift} this term costs at most the difference of the list norms at $s_i,s_{i+1}$. The norms therefore do not increase. This proves~\eqref{eq:lamantin-ratio-error}.
\end{proof}

\paragraph{Consequences at all the observed entrances.}
The effect of the incoming ratio can now be read separately from that of the differentiated velocities. In particular, if its positive orders vanish at entry, the leading transport in~\eqref{eq:lamantin-ratio-transport} leaves it constant. We give the estimate without imposing this condition.

\begin{corollary}[The two coefficients and the first derivative at entry]\label{cor:lamantin-transport-entry}
In dimension $3$, under the assumptions of Proposition~\ref{prop:lamantin-ratio-transport}, let $s_1=r_{**}/16$ and take $J$ in~\eqref{eq:three-backward-orders} large enough to cover the central orders at each entrance. For $1\leq b\leq m$ one has at $x_*$
\bse
\bel{eq:lamantin-transport-values}
 \bigl|R_b-R_1\bigr|
 \lesssim \frac{v}{a r_*}+\frac1{aB_L}
      +\frac{v}{r_\circ}\Bigl(\sum_{i<b}\frac1{d_i}\Bigr)|R_1|_{s_1,p_1,+},
 \qquad
 \frac{|S(l_b)|}{|S(l_1)|}\asymp
 \frac{|T(l_b)|}{|T(l_1)|}\asymp\sqrt{d_b/a}.
\ee
The radii of~\eqref{eq:lamantin-change-radii} satisfy the comparison for the first derivatives in~\eqref{eq:st-log-necessary}, even with the maximum $A_h$ in~\eqref{eq:lamantin-split-orders}. More precisely, one has
\bel{eq:lamantin-transport-first}
 \sum_{h=2}^{m-1}\log\Bigl(1+\frac{A_h}{2\nu_h}\Bigr)
 \leq\log\frac{r_2}{r_m}\lesssim1+\Theta\lesssim1+\log\ell .
\ee
With the frozen cutoff~\eqref{eq:smaller-frozen-order}, at every entrance including the last one, one has
\bel{eq:lamantin-transport-central}
 \|\ehat C_b\|_{G^\infty_{s,z(l_b)|K_b-2}(\Mcal_{l_b})}
 \lesssim\frac{\sqrt D\,\ell^C}{r_*}=o\bigl(\hder(l_b)\bigr).
\ee
\ese
\end{corollary}

\begin{proof}
Apply the last radius comparison of Proposition~\ref{prop:lamantin-ratio-transport} to~\eqref{eq:lamantin-ratio-transport} after subtracting the constant $R_1(x_*)$. The full norm of the result at $s_i$ through $p_i$ is at most $|R_1|_{s_1,p_1,+}$, since the derivative term costs at most the difference of norms. At order zero the derivative therefore costs at most $C|R_1|_{s_1,p_1,+}/r_\circ$. Summing the changes and using~\eqref{eq:lamantin-ratio-error} proves the first inequality of~\eqref{eq:lamantin-transport-values}. Its last term is bounded by~\eqref{eq:lamantin-change-test} and the initial bounds on the two logarithms. The product estimate~\eqref{eq:lamantin-change-control} and $2G_i=\Lambda_i-\sigma_i R_i$ then give the two individual comparisons.

By~\eqref{eq:lamantin-all-first} and the lower speed bound~\eqref{eq:three-log-speed}, we have $A_h\lesssim B_L^{-1}+v/r_{h+1}$, since $r_{h+1}\lesssim\ell^C$. Also $\nu_h\geq d_h/2$. Consequently $1+A_h/(2\nu_h)\leq r_h/r_{h+1}$ for $M$ large in~\eqref{eq:lamantin-change-radii}. The lower radius bound of Step~{\bf 2} of Lemma~\ref{lem:lamantin-change-radius} and $\mathcal R\lesssim\ell^{4+2\beta}$ give~\eqref{eq:lamantin-transport-first}.

Finally the free amplitude bound and exponentiation of $G_b-G_b(x_*)$ give $\|C_b\|_{r_*,p_b}\lesssim\ell^C$. At order $k$ of $\ehat C_b$ the ratio of the Gevrey weight in the central estimate~\eqref{eq:three-entry-central} to the available weight of order $k+1$ is
\begin{equation*}
 \frac{\sqrt D}{r_*}\frac{k+1}{(k!)^{s-1}}
                 \Bigl(\frac{z(l_b)\sqrt D}{r_*}\Bigr)^k .
\end{equation*}
The last base is $o(1)$ by the prescribed radius~\eqref{eq:prescribed-spatial-radius} and comparability of times. The central estimate applies since $p_b\geq J+2$. Together with $\hder(l_b)\gtrsim D^{5/6}$ from~\eqref{eq:inverse-radius-factor}, this proves~\eqref{eq:lamantin-transport-central}.
\end{proof}

\paragraph{Range of the comparison.}
For every fixed $\beta>2$ the test~\eqref{eq:lamantin-change-test} follows, under the preceding assumptions on the data and the earlier history, if
\begin{equation*}
 m\leq c'\,a B_L,\qquad m v\leq c'\,a\mathcal R
\end{equation*}
with $c'$ sufficiently small. Indeed $|h_i-H_1(x_*)|\lesssim m/B_L+D^{-1/6}\ell^C$, so $d_i\geq\delta_0a$ and $\Theta\lesssim c'$ for $L$ large. In particular $\ell^{\beta/2}\leq c''\sqrt L$ suffices by the dyadic count. When the differentiated speeds have the favorable sign described after~\eqref{eq:lamantin-signed-close}, one can instead use the actual growing $d_i$ in~\eqref{eq:lamantin-change-test}.

The comparison~\eqref{eq:lamantin-transport-first} estimates the first derivatives on this alternation. We obtained~\eqref{eq:lamantin-transport-central} directly from the finite orders at entry. This argument does not require the separate inequalities~\eqref{eq:lamantin-quadratic}, and it does not prove them outside the range of Proposition~\ref{prop:lamantin-signed-window}. At a visit to wall $3$, the terms involving $\theta_i-\theta_{i+1}$ and $E\eta_i$ in~\eqref{eq:lamantin-change-full} must be included before the next use of the scalar recurrence.

\paragraph{Comparison from the count at the first entrance.}
For a fixed ratio of times we can deduce the comparison of the two recurrences from the earlier count alone, with a smaller constant in that count. The point is to use the larger radius available in the direction in which the two coefficients differentiate each other. In the other directions we keep the radius of Lemma~\ref{lem:lamantin-frame-start}.

\begin{proposition}[Comparison using the count through the first entrance]\label{prop:lamantin-count-only}
Let $n=3$, $1<s<2$, $\beta>2$ and $\lambda>1$ be fixed. Take the pointed rolling development with the preparation of Proposition~\ref{prop:lamantin-direction}, in the billiard gauge on the balls of Section~\ref{subsec:three-quadratic}, with the bootstrap bounds for logarithmic thickness. Let $l_1,\ldots,l_m$ be $m\geq4$ alternating entrances at walls $1,2$ without an intervening visit to wall $3$, with $L^8\leq 2+l_1$ and $D=2+l_m\leq\lambda(2+l_1)$. Assume~\eqref{eq:three-direction-count} through $l_1$ with a sufficiently small constant depending on $\lambda$. Set
\bel{eq:lamantin-change-aligned}
 \mathcal R_X\coloneqq\min\{B_L,\ell^{4+2\beta}\},\qquad
 X\coloneqq\sum_j P^j(x_*)\ehat_j,\qquad
 \alpha_X\coloneqq\min\{1,\sqrt L/\mathcal R_X\}.
\ee
Use the norm $\|\cdot\|^X_{r,p}$ with weights $(r/\sqrt D)^k/k!$ in the ordered fields $X,\alpha_X\ehat_1,\alpha_X\ehat_2,\alpha_X\ehat_3$. For large $L$, without imposing~\eqref{eq:lamantin-change-test}, both recurrences~\eqref{eq:lamantin-scalar-transfer} and~\eqref{eq:lamantin-ratio-transport} are well defined. For some fixed $c_X>0$ one has
\bse
\bel{eq:lamantin-two-comparisons}
 \max_{1\leq b\leq m}
 \Bigl(\frac{\|H_b-H_b^\circ\|^X_{c_X\mathcal R_X,p_b}}{a}
       +\|R_b-R_b^\circ\|^X_{c_X\mathcal R_X,p_b}\Bigr)
 \lesssim \frac{1}{a\mathcal R_X}.
\ee
At all these entrances one has $|H_b(x_*)|\asymp a$ and
\bel{eq:lamantin-count-ratio}
 |R_b(x_*)-R_1(x_*)|
 \lesssim \frac{1+mv}{a\mathcal R_X},\qquad
 \sum_{h=2}^{m-1}\log\Bigl(1+\frac{A_h}{2\nu_h}\Bigr)
 \lesssim \frac{m}{a B_L}+D^{-1/7}.
\ee
\ese
The bound~\eqref{eq:lamantin-transport-central} for the numerator holds with $r_*$ replaced by $c_X\min\{\sqrt L,\mathcal R_X\}$. The final reflection may be unfinished.
\end{proposition}

The smallness required of the earlier count depends on $\lambda$ through the comparison~\eqref{eq:lamantin-count-small} below. In particular, the estimate~\eqref{eq:lamantin-count-ratio} alone does not allow us to restart the proof with the same constant on an unbounded sequence of intervals.

\begin{proof}
\noindent{\bf 1.} \emph{The number of future entrances at comparable times.}
Let $B$ be the dyadic scale of $2+l_1$ and $z_*=\vatot(l_1,x_*)$. Count only entrances up to $l_1$ in $n_{B/2}$ and $n_B$. The two time comparisons in the proof of Proposition~\ref{prop:three-count-growth} give
\bel{eq:lamantin-count-backward}
 m\lesssim_\lambda 1+z_*|u_1|
       \lesssim_\lambda 1+n_{B/2}(l_1)+n_B(l_1).
\ee
For the first bound, the total position is comparable to $z_*$ between $l_1$ and $l_m$ by integration of $\vbtot\lesssim\vatot/(2+t)$. If $z_*/\sqrt B$ is bounded, the short interval count of Proposition~\ref{lem:weighted-entrances} suffices. Otherwise $\va^1+\va^2\asymp_\lambda B/z_*$ throughout the interval. Each of the $m-1$ free flights covers a height at least $c_\lambda B/z_*$ at speed at most $C_\lambda|u_1|$. Here we used the affine progression and the fact that the switching heights are $o(B/z_*)$. The available time is at most $2\lambda B$.

For the other bound, use the interval $(2+l_1)/2\leq2+t\leq2+l_1$. For large $z_*/\sqrt B$ a visit to wall $3$ is excluded there by the chamber inequalities. Each earlier incoming speed has modulus at least $|u_1|/2$ on the alternation meeting this interval. Both a free flight and a bounce, including the parts cut off by the endpoints, take at most $CB/(z_*|u_1|)$ by the height and displacement estimates of Step~{\bf 2} of the cited proof. At most one passage starts before this interval and overlaps it. This proves~\eqref{eq:lamantin-count-backward} even if $l_1$ is in the middle of a dyadic interval.

Write $c_{\rm in}$ for the constant in the earlier count. Since $\sqrt{\zeta_i}\asymp B_L^{-1}$ and $a\asymp\sqrt{1+\mathcal V(B)/B_L^2}$ by Proposition~\ref{prop:lamantin-drift} at $l_1$, monotonicity of $\mathcal V$ gives
\bel{eq:lamantin-count-small}
 \frac{m}{a B_L}\lesssim_\lambda c_{\rm in}+B_L^{-1},\qquad
 \frac{m}{a\mathcal R_X}\lesssim_\lambda c_{\rm in}+o_L(1).
\ee
For an occupied earlier interval apply the directional count at its last entrance up to $l_1$. The second estimate follows from $m\lesssim_\lambda\ell^{\beta/2}$ when $\mathcal R_X=\ell^{4+2\beta}$. In particular $d_i\asymp a$, with $|h_i-H_1(x_*)|\leq a/4$ by the pointwise projection in~\eqref{eq:three-speed-angle} with the direction frozen at $l_1$, and $\Theta\lesssim_\lambda c_{\rm in}+o_L(1)$. By first choosing $c_{\rm in}$ small and then $L$ large we obtain~\eqref{eq:lamantin-change-test} with $\mathcal R_X$ in place of $\mathcal R$ and $\delta_0=1/2$.

\vskip.2cm
\noindent{\bf 2.} \emph{The radius in the third frame direction.}
We verify the replacement of the norm in Lemma~\ref{lem:lamantin-change-radius}. If $\mathcal R_X\leq\sqrt L$, it equals $\ell^{4+2\beta}$, and the previous estimates apply after a fixed reduction of the radius to include the field $X$. Otherwise $\ell^{4+2\beta}>\sqrt L$, so $D$ exceeds any fixed power of $L$ for large $L$. In the earlier history used in Lemma~\ref{lem:lamantin-frame-start}, all entrances with $\widetilde t_j=2+l_j\geq\sqrt D$ then follow the first entrance at scale $L^8$. In~\eqref{eq:three-speed-loss} take $l_1$ as the last observation, so the fixed direction is precisely $X$. At these earlier entrances the scale satisfies
\begin{equation*}
 \chi_j\gtrsim\min\{B_L,\widetilde t_j^{\kappa/2}\}\gtrsim\mathcal R_X .
\end{equation*}
In fact the two radii in that proof are bounded below by fixed multiples of $\chi_j/\sqrt{\widetilde t_j}$ for $X$ and $\sqrt{L/\widetilde t_j}$ for each $\ehat_k$. The latter gives $\mathcal R_X/\sqrt{\widetilde t_j}$ for $\alpha_X\ehat_k$. Hence the proof of Lemma~\ref{lem:lamantin-frame-start} applies in the indicated fields at a fixed small multiple of $\mathcal R_X/\sqrt D$. In particular restriction of the positive orders at the first $\widetilde t_j\geq\sqrt D$ still gains $C\sqrt{\widetilde t_j/D}$. In the subsequent algebraic changes of the frame we use the same bounds on the integrals as there. An unscaled derivative of an integral is estimated with the available radius $c'\sqrt{L/\widetilde t_j}$ in its own direction. This gives
\begin{equation*}
 |P|^X_{c'\mathcal R_X,p_1,+}\lesssim D^{-1/8},\qquad
 |G_1|^X_{c'\mathcal R_X,p_1,+}
     +a^{-1}|H_1|^X_{c'\mathcal R_X,p_1,+}\lesssim1
\end{equation*}
after decreasing $c'$ if necessary.

The derivative in the equations is still $E$, with its variable coefficients. We write
\begin{equation*}
 E=X+\sum_j \alpha_X^{-1}\bigl(P^j-P^j(x_*)\bigr)(\alpha_X\ehat_j).
\end{equation*}
Since $\alpha_X^{-1}\leq\ell^{4+2\beta}$, the extra coefficients cost $O(D^{-1/8}\ell^{4+2\beta})$ in the full norm. This proves~\eqref{eq:lamantin-change-shift} in the new fields. The velocity bounds~\eqref{eq:lamantin-change-speeds} use the same pairings for bounded linear combinations of the fixed fields. All higher orders cost at most an additional fixed factor per order, absorbed at the smaller radius in the estimate of the third derivative. The transfer errors remain rapidly decreasing under the same change.

\vskip.2cm
\noindent{\bf 3.} \emph{The signed comparison at the larger radius.}
We repeat Steps~{\bf 2}--{\bf 4} of Lemma~\ref{lem:lamantin-change-radius} with initial radius $\varepsilon_0 c'\mathcal R_X$. There is one change in the smallness estimate. The contribution $m\mathcal R_X v/(aB_L^2)$ in the estimates of $N_2/a$ and of the logarithms is at most $C m/(aB_L)$ since $\mathcal R_X\leq B_L$ and $v\lesssim1$. By~\eqref{eq:lamantin-count-small} this is as small as required on choosing $c_{\rm in}$ after the constants in the induction. All the radii stay above a fixed multiple of $\mathcal R_X$. The comparison in Proposition~\ref{prop:lamantin-scalar-transfer} and the signed estimate in Proposition~\ref{prop:lamantin-ratio-transport} now apply with $\epsilon\lesssim1/\mathcal R_X$. In the restriction for lists there are at most $4^k$ ordered derivatives, still absorbed by $8^{-k}$. The sum in~\eqref{eq:lamantin-ratio-square} is bounded directly by~\eqref{eq:lamantin-count-small} and $d_i\asymp a$. This proves~\eqref{eq:lamantin-two-comparisons}.

The transport of the initial ratio gives the first bound in~\eqref{eq:lamantin-count-ratio} by the proof of Corollary~\ref{cor:lamantin-transport-entry}. The estimate of $A_h$ in the original fields follows from~\eqref{eq:lamantin-all-first} at the first entrance using the earlier count, as in Step~{\bf 1} of Proposition~\ref{prop:lamantin-signed-window}. Since $\nu_h\gtrsim a$, summation gives the second bound. Finally the radius in each unscaled fixed field is at least $c_X\alpha_X\mathcal R_X/\sqrt D$. The central comparison of the same corollary proves the last conclusion.
\end{proof}

\paragraph{A visit to the third wall in the same time interval.}
The extra terms of~\eqref{eq:lamantin-change-full} have different sizes. A change of $\theta_i$ modifies the coefficient of a logarithmic derivative. The change $\eta_i$ of the logarithm itself already contains the small integral at wall $3$.

\begin{corollary}[The terms across wall $3$ at comparable times]\label{cor:lamantin-gap}
Take the data, bootstrap bounds and earlier count of Proposition~\ref{prop:lamantin-count-only}, with $m\geq2$ recorded entrances at walls $1,2$ and $D=2+l_m\leq\lambda(2+l_1)$. Allow repeated labels and assume at least one intervening visit to wall $3$. With the notation and fields of~\eqref{eq:lamantin-change-aligned}, for some fixed $c_\lambda>0$ one has
\bel{eq:lamantin-gap-transfer}
 \max_{2\leq b\leq m}
 \Bigl(\|\mathcal S_b\|^X_{c_\lambda\mathcal R_X,p_b}
       +\|H_b-H_1\|^X_{c_\lambda\mathcal R_X,p_b}
       +a\|R_b-R_1\|^X_{c_\lambda\mathcal R_X,p_b}\Bigr)
 \lesssim_\lambda \mathcal R_X^{-1}.
\ee
The sum with $E\eta_i$ in~\eqref{eq:lamantin-change-full} costs at most $D^{-1/2}\ell^C$ in the same norm. The numerator estimate of Proposition~\ref{prop:lamantin-count-only} holds at all the recorded entrances.
\end{corollary}

\begin{proof}
At a visit to wall $3$ the chamber inequalities give $\vatot\lesssim\sqrt D$. By the comparison of total positions in~\eqref{eq:lamantin-count-backward}, the normalized position is bounded throughout this fixed range of times. Proposition~\ref{lem:weighted-entrances} then bounds the total number of passages by a constant depending on $\lambda$. We may restrict the radius by a fixed factor at each passage, starting with Step~{\bf 2} of Proposition~\ref{prop:lamantin-count-only}. Between two recorded entrances at most one reflection at wall $3$ occurs. The two orders in $p_i-p_{i+1}$ suffice for both transfers.

At each incoming normal the projection used in~\eqref{eq:lamantin-change-speeds} bounds the norm of the speed by $C/\sqrt D$, including at wall $3$. This part of the estimate uses only the bounded dual norm of the incoming normal, the pairings from the preparation and $\mathcal R_X\leq B_L$. The inverse of the coefficient at wall $3$ has norm at most $\ell^C$ initially by Lemma~\ref{lem:lamantin-frame-start} in the fields of~\eqref{eq:lamantin-change-aligned}. On each complete passage the integral costs $D^{-1/2}\ell^C$ by~\eqref{eq:upper-primitive}, as long as the incoming coefficients and their inverses cost at most powers of $\ell$. After restriction its unscaled first derivatives cost at most a power of $\ell$. Thus~\eqref{eq:upper-transfer} preserves the polynomial bounds in $\ell$ on the other components. The frame and the protected coefficient at wall $3$ change only algebraically, by $O(D^{-1/2}\ell^C)$, so the bound for the inverse at that wall persists.

At walls $1,2$ use~\eqref{eq:lamantin-change-step} for the reflection and free flight up to the next entrance of any label. By~\eqref{eq:lamantin-change-shift}, the increment of $H$ costs $C/\mathcal R_X$ provided the positive orders of the two logarithms stay bounded. At wall $3$, $T$ is protected and $S$ changes by $-I\vS_1{}^3$ up to the local errors. This costs $D^{-1/2}\ell^C$ and gives the same bound on the change of either logarithm there. At the initial entrance both logarithms have bounded positive orders, and the product has inverse norm at most $C/a$ after restriction. At each subsequent free end the relative change of the product is $O_\lambda(1/(a\mathcal R_X))$. Expanding its logarithm gives the same bound for the change of the other logarithm at walls $1,2$, where the active logarithm is protected. Since the number of passages is bounded, this improves a bound allowing one extra unit on the positive sums and twice the initial inverse norm for the product. It also justifies the polynomial bounds for the coefficients and their inverses used above. This proves the last two estimates in~\eqref{eq:lamantin-gap-transfer} without taking an inactive logarithm inside a bounce.

Finally the velocity transfer gives $\|\theta_i-\theta_{i+1}\|\lesssim_\lambda D^{-1/2}$ and $\|\theta_{i+1}-c_b\|\lesssim_\lambda D^{-1/2}$. For the latter bound, use the bounded normalized position at the first entrance for the velocity value and the bounded dual norms of the coordinate covectors there for the projected derivatives. Then sum the changes on the bounded number of passages. The derivative $E$ after restriction costs $C_\lambda\sqrt D/\mathcal R_X$. Substitution in~\eqref{eq:lamantin-change-full} proves the estimate for $\mathcal S_b$ and the smaller bound for the term with $E\eta_i$. The same central comparison as in Corollary~\ref{cor:lamantin-transport-entry} gives the numerator estimate.
\end{proof}

\paragraph{Joining two alternations in the moving frame.}
We next pass directly from the last entrance of one alternation to the first entrance of the next. Freezing the field separately on each side would leave two terms involving derivatives of the ratio. We keep the actual field $E_i=\ve_3(l_i)$ at each entrance and account for its change in the fixed frame. The calculation also applies if a dyadic boundary merely divides a single alternation.

Use the numbering of~\eqref{eq:lamantin-mid-speed}, omitting wall $3$ from the list and including its transfers. Keep $c_i=\vb^1(l_i)$ and put $\mathfrak h_i=(2\vbtot+\vb^1)(l_i)$, using the linear form in~\eqref{eq:lamantin-moving}. Define the residuals by
\bel{eq:lamantin-join-errors}
 \begin{aligned}
 r_i&=c_i-c_{i+1}-\sigma_i u_i,\qquad
 s_i=\mathfrak h_{i+1}-\mathfrak h_i-u_i,\\
 e_i&=2(H_{i+1}-H_i)-E_i u_i+u_i E_iG_i .
 \end{aligned}
\ee
The first two residuals come from the velocity transfers. The third includes the algebraic change of the product, in particular during an intervening visit to wall $3$. As before, $\eta_i$ denotes the change of the logarithm of the coefficient active at $l_i$, evaluated at the next listed entrance. We use this quantity only when both of its endpoint values are defined.

\filbreak
\begin{lemma}[Cancellation of the common endpoint]\label{lem:lamantin-join}
For a finite list of these entrances one sets
\bel{eq:lamantin-join-value}
 Z_i=2H_i-E_i \mathfrak h_i-\sigma_i c_i E_iG_i .
\ee
At changes of label assume that both factors of $H_i$ are nonzero. For any two indices $a<b$ one has the identity of spatial jets
\bse
\bel{eq:lamantin-join}
 Z_b-Z_a=-\sum_{\substack{a<h\leq b\\ h\in\mathcal J}}
    \sigma_h c_h E_h\log|H_h|+\sum_{a\leq i<b}\mathcal D_i ,
\ee
\bel{eq:lamantin-join-remainder}
 \begin{aligned}
 \mathcal D_i={}& e_i-E_i s_i+\sigma_i r_i E_iG_i
               -(E_{i+1}-E_i)\mathfrak h_{i+1}\\
 &-\sigma_i c_{i+1}\bigl((E_{i+1}-E_i)G_i+E_{i+1}\eta_i\bigr).
 \end{aligned}
\ee
\ese
At a repeated label one omits the corresponding term in the first sum. At the center every coefficient $-\sigma_h c_h$ in the first sum is positive for incoming reflections at nonnegative heights with future causal velocity.
\end{lemma}

\begin{proof}
By the local difference of~\eqref{eq:st-log-wall-change} we have
\begin{equation*}
 \sigma_{i+1}G_{i+1}-\sigma_i G_i
 =\sigma_{i+1}{\bf1}_{\{i+1\in\mathcal J\}}\log|H_{i+1}|+\sigma_i\eta_i ,
\end{equation*}
where we omit the first term on the right at a repeated label. Subtracting the two consecutive expressions in~\eqref{eq:lamantin-join-value} cancels $E_i u_i$ against $E_i(\mathfrak h_{i+1}-\mathfrak h_i-s_i)$. The terms with $G$ reduce to
\begin{equation*}
 \sigma_i r_i E_iG_i+
 c_{i+1}\bigl(\sigma_i E_iG_i-\sigma_{i+1}E_{i+1}G_{i+1}\bigr).
\end{equation*}
Apply $E_{i+1}$ to the local difference and keep $E_i-E_{i+1}$ on $G_i$. This gives~\eqref{eq:lamantin-join-remainder} with a coefficient $-\sigma_i c_{i+1}$ for $E_{i+1}\eta_i$ whether the label changes or repeats. Summing gives~\eqref{eq:lamantin-join}, since every intermediate $Z_i$ occurs with opposite signs. At wall $1$ the incoming speed is $2c_i<0$. At wall $2$ one has $\vb^2<\vb^1$ and $\vb^1+\vb^2\geq0$ by causality, so $c_i>0$.
\end{proof}

\paragraph{Summable errors at the joins.}
Here is a sufficient estimate at the center that distinguishes the common endpoint from the term still to be controlled. Put $d_i=\rho(l_i)$ in this paragraph and write $K(d_i)=(1+\log d_i)^p$ for a fixed sufficiently large $p$. Suppose the number of listed entrances in a doubled radial interval is $O(K(d_i))$, the fields $E_i$ are bounded, and one has
\bel{eq:lamantin-join-size}
 \begin{aligned}
 |c_{i+1}|+|e_i|+|E_i s_i|+|E_{i+1}-E_i|
    &\lesssim K(d_i)/d_i,\qquad |r_i|\lesssim K(d_i)/d_i^2,\\
 |\ehat \mathfrak h_{i+1}|+|E_{i+1}\eta_i|+d_i^{-1}|\ehat G_i|
    &\lesssim K(d_i) .
 \end{aligned}
\ee
The field difference here is taken in the common fixed frame. The bound for $E_{i+1}\eta_i$ allows an order-one derivative even when $\eta_i$ is small. These are sufficient hypotheses for summation, to be checked on the interval in question. Each term in~\eqref{eq:lamantin-join-remainder} is then $O((K(d_i))^3/d_i)$. Consequently, uniformly in the last entrance,
\bel{eq:lamantin-join-tail}
 \sum_{a\leq i<b}|\mathcal D_i(x_*)|
 \lesssim d_a^{-1}(1+\log d_a)^{4p}.
\ee
This estimate follows by summing first over $2^j d_a\leq d_i<2^{j+1}d_a$ and then over $j\geq0$. The expansion removes all artificial ends. The term in~\eqref{eq:lamantin-join} involving $E_h\log|H_h|$ has coefficients of one sign, so a change of label by itself gives no further cancellation in its absolute bound.

For completeness, whenever both logarithms exist at each listed entrance, the same local difference with $R_i=\log|S/T|(l_i)$ gives
\bel{eq:lamantin-join-ratio}
 R_b-R_a=\sum_{i=a}^{b-1}\sigma_i
       \bigl(\log|H_{i+1}|-\log|H_i|-2\eta_i\bigr) .
\ee
Indeed $R_i=\sigma_i(\log|H_i|-2G_i)$. Thus the two sums to propagate are different. The equation for $Z$ involves the spatial derivative of the logarithm of the product at changes. The equation for $R$ involves signed differences of its values at all successive entrances. Neither identity requires an inactive logarithm in the interior of a bounce.

\section{Counting returns before the first small exit}\label{sec:three-count}
\subsection{The number of returns during the ascent into a cusp}
\label{subsec:lamantin-records}

The estimate for the number of returns in~\eqref{eq:lamantin-count-prob} leaves open the possibility of summing over all time intervals by using the preceding masses in~\eqref{eq:lamantin-stop-count}. We now determine how much the earlier masses reduce the count. On the way up to a large height the normal speeds are still small. Many reflections can therefore occur before their contribution to the denominator becomes appreciable.

\paragraph{The scale of a first contact.}
We keep $n=3$, $1<s_{\rm seed}<s<2$, $\beta>2$ and the law of Proposition~\ref{prop:lamantin-direction}. We return to the standard logarithmic wall rate. Here $W(B,t)$ denotes the denominator of the count, independently of the earlier choice of wall rate. For $\gamma\geq0$ we set
\bel{eq:lamantin-relaxed}
 \begin{aligned}
 F_\gamma(B)&=\bigl(1+\log(1+\log B)\bigr)^\gamma,\qquad
 W(B,t)=\sqrt{B_L^2+\mathcal V^{\rm int}(B,t)},\\
 \mathcal N_\gamma(t)&=\max_B\frac{N_B(t)}{F_\gamma(B) W(B,t)} .
 \end{aligned}
\ee
Here $\mathcal N_0=\mathcal N$. We first work on histories on which the estimates for a single passage and the comparison with a geodesic are available. We will apply the result unconditionally to the two stops in~\eqref{eq:lamantin-stops}. For larger count levels we will specify separately the continuation estimates needed to use it.

\paragraph{Large digits relative to the preceding digits.}
Let $\xi$ be the forward endpoint in the upper half-plane of a ray starting at a point $P$ of a fixed compact subset of the chamber interior. We discard the null set of rational endpoints and infinity for angular measure. Write $\xi=[m;a_1,a_2,\ldots]$, where $m=\lfloor\xi\rfloor$. For $j\geq1$ let
\bel{eq:lamantin-digit-size}
 V_j=\Bigl(B_L^2+\sum_{1\leq i<j}a_i^2\Bigr)^{1/2},\qquad
 V_j^*=\max\bigl(\{B_L\}\cup\{a_i:1\leq i<j\}\bigr),\qquad
 f_j=(1+\log j)^\gamma .
\ee
The sum will give an upper bound for the accumulated mass on a typical infinite ray. For the probability of a first contact we need only the largest earlier digit. The index $j$ counts continued fraction digits, independently of the numbering of the entrances.

\begin{lemma}[Two estimates for large digits]\label{lem:lamantin-digits}
For $0\leq\gamma\leq1/3$ and each fixed $B_L\geq2$, for almost every direction at $P$ one has
\bel{eq:lamantin-record-lower}
 \limsup_{j\to\infty}\frac{a_j}{V_j f_j^3}=\infty .
\ee
For $\gamma>1/3$, every fixed $c>0$ and normalized angular measure $d\omega$ one has, uniformly in $P$,
\bel{eq:lamantin-record-upper}
 \int\sum_{j\geq1}
 {\bf1}_{\{a_j\geq c V_j^*f_j^3\}}
 \Bigl(1+\log^+\frac{a_j}{V_j^* f_j^3}\Bigr)\,d\omega
 \lesssim_{c,\gamma}(1+\log B_L)^{1-3\gamma}.
\ee
Here $\log^+ u=\max(0,\log u)$.
\end{lemma}

\begin{proof}
\noindent{\bf 1.} \emph{Conditioning on the first digits.}
For $P=x_0+i\eta_0$, the map $z\mapsto(z-P)/(z-\bar P)$ gives the angular density $\eta_0/(\pi((\xi-x_0)^2+\eta_0^2))$. Its sum over integer translates is bounded uniformly. It suffices to work with Lebesgue probability on $x=\xi-m\in(0,1)$. Write $\mathcal F_{j-1}$ for the first $j-1$ digits. On any such cylinder the inverse of the iterated map in~\eqref{eq:elephant-gauss} has absolute derivative $(q_{j-1}+q_{j-2}u)^{-2}$ at $0<u<1$, where $q_i$ are the convergent denominators, $q_{-1}=0$, $q_0=1$. The density after normalization varies by a factor at most four. The condition $a_j\geq r$ is $u\leq1/\lceil r\rceil$, so for $r\geq1$ we have
\bel{eq:lamantin-digit-tail}
 c_0/r\leq\mathbb P(a_j\geq r\mid\mathcal F_{j-1})\leq C_0/r .
\ee

\vskip.2cm
\noindent{\bf 2.} \emph{The sum for the upper estimate.}
Iterating the lower bound for the conditional probability gives
$\mathbb P(V_j^*<r)\leq\exp(-c_0(j-1)/r)$ for $r>B_L$. Integrating the tail of $1/V_j^*$ over $(0,1/B_L)$ yields $\mathbb E(1/V_j^*)\lesssim(B_L+j)^{-1}$. Conditional on $\mathcal F_{j-1}$, the expected summand in~\eqref{eq:lamantin-record-upper} is at most $C_c/(V_j^* f_j^3)$ by~\eqref{eq:lamantin-digit-tail}, integrating the logarithm over its positive levels. Splitting at $B_L$ and using an integral for the tail, we obtain
\begin{equation*}
 \sum_{j\geq1}\frac{1}{(B_L+j)(1+\log j)^{3\gamma}}
 \lesssim_\gamma (1+\log B_L)^{1-3\gamma}.
\end{equation*}
For the part below $B_L$ we split once more at $\sqrt{B_L}$.

\vskip.2cm
\noindent{\bf 3.} \emph{The sum for the lower estimate.}
We set $g(v)=\log(1+\log v)$. The upper bound in~\eqref{eq:lamantin-digit-tail} gives
\begin{equation*}
 \mathbb E\bigl(\log(V_{j+1}/V_j)\mid\mathcal F_{j-1}\bigr)
 \leq\int_0^\infty\frac{u}{1+u^2}
       \min\Bigl(1,\frac{C_0}{V_j u}\Bigr)\,du
 \lesssim V_j^{-1}.
\end{equation*}
Thus the conditional expectation of the nonnegative increment of $g$ is at most $C/(V_j(1+\log V_j))$. The sum of these bounds diverges almost surely. Indeed, summing only the increments for which the cumulative bound through that index is at most an integer $k$ gives expectation at most $k$, since the restriction is $\mathcal F_{j-1}$-measurable. On the event of a finite total bound some $k$ would include every increment, contradicting $g(V_j)\to\infty$.

Since $V_j\geq\sqrt{j}$, the series $\sum_j1/(V_j f_j^3)$ diverges for $3\gamma\leq1$. For each positive integer $h$ the conditional probabilities $p_j$ of $a_j\geq hV_j f_j^3$ therefore have divergent sum by~\eqref{eq:lamantin-digit-tail}. Starting at any index $b$, the probability of no such event through $n$ and $\sum_{j=b}^n p_j\geq k$ is at most $e^{-k}$. Indeed the expectation of the indicator of no event times $\exp(\sum_{j=b}^n p_j)$ is at most one by successive conditioning, since $(1-p_j)e^{p_j}\leq1$. Letting $n$, then $k$, tend to infinity proves infinitely many occurrences. Taking all $h$ proves~\eqref{eq:lamantin-record-lower}.
\end{proof}

\paragraph{The time and height of an excursion.}
We use the coordinates in~\eqref{eq:triangle-upper-half}. Write $\Gamma(\tau)=P\cosh\tau+\omega\sinh\tau$ and take $\tau=0$ at $P$. The images of $\{\eta>1\}$ with distinct points at infinity have disjoint interiors. Indeed a change of chart with nonzero lower left entry sends a height $\eta>1$ to a height at most $1/\eta$. Within such a region the unfolded chambers are the strips between consecutive vertical lines $x\in\frac12\mathbb Z$. Folding uses only the first two walls there.

\filbreak
\begin{lemma}[Heights in successive cusp charts]\label{lem:lamantin-height}
Every sufficiently high visit of the forward ray lies either in the original chart or in a chart sending a convergent $p_{j-1}/q_{j-1}$ of $\xi$ to infinity. In the latter chart, for $a_j$ sufficiently large, the height $h$ and the horizontal coordinate $x$ satisfy
\bse
\bel{eq:lamantin-peak}
 h(\tau)=\frac{A_j}{\cosh(\tau-\tau_j)},\qquad
 |x'(\tau)|=\frac{h(\tau)^2}{A_j},\qquad A_j\asymp a_j ,
\ee
\bel{eq:lamantin-time-peak}
 \tau_j=\log\bigl(a_j q_{j-1}^2(1+\xi^2)\bigr)+O(1) .
\ee
\ese
The large peaks occur in order of increasing $j$. At any sufficiently high point in chart $j$ one has $\tau\geq c j-C$. The constants are uniform over the given compact set of starting points. In the original chart a high visit requires large $|m|$ and has height at most $C(1+|m|)$.
\end{lemma}

\begin{proof}
For a chart with pole $p/q$, $q\geq1$, the first two inequalities in~\eqref{eq:cusp-convergent} imply $\eta\leq1/(Hq^2)$ and $|x-p/q|\leq1/(Hq^2)$ at chart height at least $H$. For $H$ large this is below half the initial height in the original chart. The point is on the descending side of the original semicircle, whose radius is at least $\eta_0$. Thus $|x-\xi|\leq\eta^2/\eta_0$ with a uniform constant. The convergent criterion following~\eqref{eq:cusp-convergent} applies. For $q=1$ the nearest integer is either $m$ or $m+1$, the latter being the next convergent when the fractional part exceeds $1/2$.

In the chart given by the inverse continued fraction branch, the forward endpoint is $r_j=[a_j;a_{j+1},\ldots]$. The image of $P$ has real part $x_{j,0}$ and height $h_{j,0}$ with
\begin{equation*}
 |x_{j,0}|\leq 1+\frac{1}{q_{j-1}^2\eta_0},\qquad
 h_{j,0}=\frac{\eta_0}{|q_{j-1}P-p_{j-1}|^2}
 \asymp\frac{1}{q_{j-1}^2(1+\xi^2)} .
\end{equation*}
Indeed subtracting $-q_{j-2}/q_{j-1}$ from the inverse branch leaves a fraction with numerator of modulus one and denominator of modulus $q_{j-1}|q_{j-1}P-p_{j-1}|$. We also used $|\xi-p_{j-1}/q_{j-1}|\leq1$. If $|r_j-x_{j,0}|\leq h_{j,0}$ the forward height is bounded by $h_{j,0}$. Otherwise the peak is ahead and its height is
\begin{equation*}
 A_j=\frac{(r_j-x_{j,0})^2+h_{j,0}^2}{2|r_j-x_{j,0}|}.
\end{equation*}
Consequently high visits require large digits. Unit speed on that semicircle gives~\eqref{eq:lamantin-peak} and $\cosh\tau_j=A_j/h_{j,0}$, proving~\eqref{eq:lamantin-time-peak}. The original chart follows by the same circle calculation with endpoint $\xi$.

For $i<j$ one has $q_{j-1}\geq a_i q_{i-1}$, so $\tau_j-\tau_i\geq\log(a_i a_j)-C$ for two large peaks. Distinct visits above height one are disjoint. Since $|(\log h)'|\leq1$, a point above height one has $\tau\geq-\log h_{j,0}\geq c j-C$ by the Fibonacci lower bound for $q_{j-1}$. This proves the ordering and the claimed lower bound.
\end{proof}

\paragraph{A common parameter at different time scales.}
We work up to any finite observation. We use the deterministic estimates preceding Proposition~\ref{prop:lamantin-chamber}, the initial alignment $|\va(t_0)-d_0P_y|\lesssim1$, and the reflected passages, duration and entrance estimates used in Lemma~\ref{lem:lamantin-continuous} and Step~{\bf 3} of Theorem~\ref{thm:lamantin-growing}. In particular the duration relative to $2+l_i$ is $o_L(1)$ and, if $l_i$ is the first entrance of its time interval, $n_B\lesssim1+\vatot(l_i)|u_i|$. We will use the estimates on a passage even if the observation precedes its exit. None of the following comparisons requires a bound on $\mathcal N_\gamma$ in addition to those hypotheses.

\begin{lemma}[Counting reflections and measuring their speeds]\label{lem:lamantin-cusp-mass}
At an observation in the radial interval $[D,2D)$ take $P=P_y$ and the single direction $\omega_D$ used in~\eqref{eq:lamantin-arc}. One can choose an increasing parameter $\tau(t)=\log(d(t)/L)+O(1)$ for the whole preceding history such that
\bel{eq:lamantin-common-phase}
 \operatorname{dist}_{\rm hyp}\bigl(U^{-1}\va/d,\Gamma(\tau(t))\bigr)
 \lesssim d^{-1}(1+\log d)^p,\qquad
 \frac{d\tau}{d\log(2+t)}\asymp1 .
\ee
The same conclusion holds on an infinite history with the limiting direction. A bounded initial segment, including any negative values of $\tau$, stays at bounded folded height by compactness. On a time interval $I_B$ containing a point of sufficiently large chart height $h$, let $A$ denote the peak height of that semicircle and put $Q=h^2/A$. For a vertical ray in this chart one takes $1/A=0$. For the integrals in~\eqref{eq:lamantin-integrals} one has
\bel{eq:lamantin-growth-upper}
 N_B\lesssim 1+Q,\qquad M_B^{\rm int}\lesssim 1+h^3/A^2 .
\ee
If $[B,2B)\subset[2+t_0,2+t_f]$ for the final observation time $t_f$ and $Q$ exceeds a fixed constant, one has
\bel{eq:lamantin-growth-lower}
 N_B\gtrsim Q,\qquad M_B^{\rm int}\gtrsim h^3/A^2 .
\ee
On intervals outside the high visits both integrals are bounded. For a vertical ray the lower estimate is vacuous.
\end{lemma}

\begin{proof}
\noindent{\bf 1.} \emph{The phase.}
Denote the final time by $t_f$ and let $p_*=\lambda(P+\omega_D)$, with $\lambda$ the time component at $P$ of the corrected unfolded velocity at the first radius of the last shell. As in the proof of the comparison at the last shell~\eqref{eq:lamantin-phase-stopped}, $\lambda\asymp L^{-1}$ and $p_*$ differs from that velocity by a rapidly decreasing error at every visited radius. This includes the remainder of the last shell since its radii are comparable. The proof of~\eqref{eq:lamantin-distance}, summed from the current radius onwards, gives
\begin{equation*}
 Y_f=-G(\va(t_f),U(t_f)p_*)\asymp1,\qquad
 -G(\va(t),U(t)p_*)=Y_f+O\bigl(d^{-1}(1+\log d)^p\bigr).
\end{equation*}
Indeed the contribution on a passage is bounded by its integrated velocity correction times $C(1+\log d)^p/d$, and the jump costs at most this order by the turn height. Initial alignment gives the positive lower bound. On an infinite history the corrected velocity and this last scalar pairing have limits by the same summation. We then use these limits for $p_*$ and $Y_f$.

Set $\tau=\log(d\lambda/Y_f)$. The transverse coordinate of $U^{-1}\va/d$ is $O(d^{-1}(1+\log d)^p)$ as in the proof of~\eqref{eq:lamantin-phase-stopped}. The pairing with $P+\omega_D$ gives the longitudinal coordinate to the same accuracy, since for the point on the geodesic its negative pairing is $e^{-\tau}$ and the relative error in the pairing is $O(d^{-1}(1+\log d)^p)$. In fact, for $q=U^{-1}\va/d$ write $\Pi q$ for the projection orthogonal to the plane of the ray. The closest point on the complete geodesic has parameter $\tau_*$ given by
\be
 -G(q,P+\omega_D)=\sqrt{1+|\Pi q|^2}\,e^{-\tau_*}.
\ee
Thus $|\tau_*-\tau|\lesssim d^{-1}(1+\log d)^p$. This proves the distance estimate, including both branches of a turn. Finally $d\tau/dt=Y/d^2$, which proves~\eqref{eq:lamantin-common-phase}. In particular full time intervals have lengths in this parameter bounded above and below by positive constants.

\vskip.2cm
\noindent{\bf 2.} \emph{Normal speed at an entrance.}
If the height somewhere on the interval is large enough, the whole interval and its two neighbors, where observed, are high in the same chart. Their heights are comparable by~\eqref{eq:lamantin-common-phase} and $|(\log h)'|\leq1$. Throughout the interval $h\lesssim(1+\log d)^p$ by the normalized position bound. The horizontal error in~\eqref{eq:lamantin-common-phase} is therefore $o_L(1)$, since it is bounded by the distance error multiplied by $Ch$.

The wall of an entrance at $l_i$ is a vertical line $x=b$. The abscissa is constant on a vertical geodesic, and otherwise its derivative is given by~\eqref{eq:lamantin-peak}. In these coordinates its linear form on a unit point is $\pm\sqrt2(x-b)/h$ by~\eqref{eq:triangle-upper-half}. Its value on the comparison point is $O(d_i^{-2/3})$ by the switching height and~\eqref{eq:lamantin-common-phase}, with $d_i=d(l_i)$. Its derivative along the ray is $\pm\sqrt2 x'/h$ up to the same error. From $d_i p_*=Y_f(\Gamma+\dot\Gamma)$ at $\tau(l_i)$ and the free velocity estimate we obtain
\bel{eq:lamantin-speed-height}
 d_i |u_i|=\sqrt2\,Y_f\,h(\tau(l_i))/A+O(d_i^{-2/3}) .
\ee
The same upper bound applies to a passage straddling a boundary, using the entrance in the neighboring interval. For large $Q$ the main term dominates the error since $h/A=Q/h$. The bound for $n_B$ at the first entrance now gives $n_B\lesssim1+Q$.

\vskip.2cm
\noindent{\bf 3.} \emph{The lower bound.}
On a full interval the abscissa of the ray changes monotonically by at least $cQ$ by~\eqref{eq:lamantin-peak}. The unfolded positions at the ends differ by at least $cQ-o_L(1)$ horizontally. They remain in strips of width $1/2$ until a turn changes the strip to a neighbor. Hence the number of turns is at least $c'Q-C$. At most two passages are cut by the endpoints. Each complete passage contributes a quantity comparable to one to $N_B$ and, for $Q$ large, a quantity comparable to $h/A$ to $M_B^{\rm int}$ by~\eqref{eq:lamantin-speed-height} and Lemma~\ref{lem:lamantin-continuous}. This proves~\eqref{eq:lamantin-growth-lower}. The upper estimates follow by the same integral comparison with the upper count, since $(1+Q)h/A\leq1+h^3/A^2$ and the errors sum to $o_L(1)$. In the bounded part the estimate for $n_B$ and the bounded normalized speeds suffice.
\end{proof}

\subsection{Probability of reaching the count level on an infinite interval}
\label{subsec:lamantin-infinite}

\paragraph{The original count level.}
We first consider histories on which neither test has stopped the evolution at any finite time. This allows us to use one limiting direction for all their excursions. The next theorem concerns termination of a test in the proof. It makes no claim of a singularity at the stopping time.

\begin{theorem}[Almost sure contact with one of the two levels]\label{thm:lamantin-stop-finite}
Under the hypotheses of Theorem~\ref{thm:lamantin-growing}, for every sufficiently large fixed $L$ and each $B_L$ in~\eqref{eq:lamantin-preparation}, one has
\bel{eq:lamantin-stop-finite}
 \mathbb P(t_*=\infty)=0,\qquad
 \mathbb P(\mathcal E_{\rm n})\geq 1-C_\beta(\log L)^{1-\beta/2}.
\ee
More generally, on any family of infinite histories satisfying the hypotheses of Lemma~\ref{lem:lamantin-cusp-mass} and the angular domination~\eqref{eq:lamantin-arc} at all reached shells, $\sup_t\mathcal N_\gamma(t)=\infty$ almost surely on that family for $0\leq\gamma\leq1/3$. The measure here is the restriction of the initial law.
\end{theorem}

\begin{proof}
\noindent{\bf 1.} \emph{The direction of an infinite history.}
Fix the center. For the original stops Proposition~\ref{prop:lamantin-concentration} gives the comparison estimates and angular domination up to every finite observation on $\{t_*=\infty\}$. Every shell is reached on this event. The corrected directions converge by~\eqref{eq:lamantin-direction-variation}. More generally the convergence follows from the summable variation in the proof of Proposition~\ref{prop:lamantin-chamber}. For an open arc containing the limit, all sufficiently late directions belong to the arc. Fatou's lemma and~\eqref{eq:lamantin-arc} show that the limiting distribution restricted to the infinite histories is bounded by $C\,d\omega$. No division by the mass of these histories is involved. Hence we may assume~\eqref{eq:lamantin-record-lower} and $a_j\leq j^2$ eventually, the latter by~\eqref{eq:lamantin-digit-tail} and summation.

\vskip.2cm
\noindent{\bf 2.} \emph{A time on the ascending part.}
Take indices $j$ along which $a_j/(V_j f_j^3)\to\infty$. Write $A=A_j$ and choose a full dyadic time interval containing the point on the ascent at which
\bse
\bel{eq:lamantin-balance}
 h=(A^2 V_j)^{1/3},\qquad \frac{h^2}{A}=A^{1/3}V_j^{2/3},\qquad
 \frac{h^3}{A^2}=V_j .
\ee
The ratio $h/A$ tends to zero, so this interval lies strictly before the peak for large $j$. Denote its time scale by $B$. We claim that, once this interval is completed,
\bel{eq:lamantin-mass-history}
 W(B,t)^2\lesssim B_L^2+1+|m|^2+\tau_j+
          \sum_{1\leq i<j}a_i^2+h^6/A^4 .
\ee
\ese
Indeed the number of earlier intervals is $O(1+\tau_j)$ by~\eqref{eq:lamantin-common-phase}. For those meeting a high visit of peak $A_i$, the square of the second bound in~\eqref{eq:lamantin-growth-upper} is at most $C(1+A_i^2/\cosh^6(\tau-\tau_i))$. The parameter lengths of full intervals are bounded above and below, so summation of the second term costs $O(A_i^2)$ for each earlier visit. The original chart costs $O(1+|m|^2)$. In the present chart we sum only up to the observation on the ascent. The series is bounded by $C A^2/\cosh^6(\tau-\tau_j)=C h^6/A^4$ there, by geometric summation backwards. The ordering in Lemma~\ref{lem:lamantin-height} exhausts the high visits. This proves~\eqref{eq:lamantin-mass-history}.

\vskip.2cm
\noindent{\bf 3.} \emph{Divergence of the normalized count.}
By~\eqref{eq:lamantin-time-peak} and $q_i\leq(1+a_i)q_{i-1}$ we have
\begin{equation*}
 \tau_j\leq C_\xi+C\sum_{1\leq i<j}\log(1+a_i)+C\log j .
\end{equation*}
Thus $\tau_j\lesssim_\xi V_j^2$ and also $\tau_j\lesssim_\xi j\log(2+j)$ since eventually $a_j\leq j^2$. For the fixed $L$ it follows that $F_\gamma(B)\lesssim_{L,\xi,\gamma} f_j$. Equations~\eqref{eq:lamantin-balance} and~\eqref{eq:lamantin-mass-history} give $W(B,t)\lesssim_\xi V_j$. By~\eqref{eq:lamantin-growth-lower} the count therefore satisfies
\begin{equation*}
 \frac{N_B(t)}{F_\gamma(B) W(B,t)}
 \gtrsim_{L,\xi,\gamma}\Bigl(\frac{a_j}{V_j f_j^3}\Bigr)^{1/3}
 \longrightarrow\infty .
\end{equation*}
For $\gamma=0$ this contradicts survival below $\epsilon$. Integrating over the centers gives the first conclusion of~\eqref{eq:lamantin-stop-finite}. The second follows from the ridge estimate~\eqref{eq:lamantin-geom-prob}, allowing for ties.
\end{proof}

\paragraph{The sign of the velocity correction on the ascent.}
We can locate a further difficulty in passing from the finite to the infinite construction. Formula~\eqref{eq:lamantin-moving} subtracts a derivative of $2\vbtot+\vb^1$ from the product. This correction can be large on precisely the intervals used in~\eqref{eq:lamantin-balance}. Its sign can be read from the continued fraction chart before folding.

\begin{proposition}[Both signs of the correction at large excursions]\label{prop:lamantin-orientation}
Fix $L$ and consider any family of infinite histories satisfying the comparison and angular domination assumptions in the second part of Theorem~\ref{thm:lamantin-stop-finite}, without imposing the original count bound. Assume the differentiated free flight, reflection and null constraint estimates used in Lemma~\ref{lem:lamantin-normal}. Assume also that the components of $E_i=\ve_3(l_i)$ in the fixed frame converge with error $O_L(d_i^{-1}(1+\log d_i)^p)$ and that $\sqrt{\zeta_i}\asymp B_L^{-1}$ as in Proposition~\ref{prop:lamantin-direction}. Here $d_i=\rho(l_i)$. At entrances of walls $1,2$ write $\mathfrak h_i=(2\vbtot+\vb^1)(l_i)$, and let $B_i$ be the dyadic time scale of $2+l_i$. For every fixed $0\leq\gamma\leq1/3$, almost everywhere on these histories, the sequence
\bel{eq:lamantin-correction-size}
 \frac{B_L\,E_i \mathfrak h_i(x_*)}{F_\gamma(B_i)W(B_i,l_i)}
\ee
has upper limit $+\infty$ and lower limit $-\infty$. Consequently, if $H_i(x_*)$ eventually has a fixed sign, the corrected product $H_i-\frac12 E_i \mathfrak h_i$ cannot be bounded in modulus by a constant times $F_\gamma(B_i)W(B_i,l_i)/B_L$ at all late entrances.
\end{proposition}

\begin{proof}
\noindent{\bf 1.} \emph{The signed normal.}
Use the limiting null velocity $p_*$ and the ray $\Gamma$ of Lemma~\ref{lem:lamantin-cusp-mass}. We consider the limit on one infinite history, with $L$ fixed throughout. Fix a unit spacelike normal $N$ to the plane of this ray so that the ordered pair $(\dot\Gamma,N)$ is positive in the original coordinates $(x,\eta)$. We claim that at free entrances, for a single real $\alpha_*$ with $|\alpha_*|\asymp B_L^{-1}$,
\bel{eq:lamantin-signed-transverse}
 E_i\vb(l_i,x_*)=\alpha_* U_i N+O_L\bigl(d_i^{-1}(1+\log d_i)^p\bigr),
\ee
where $U_i$ is the matrix in~\eqref{eq:lamantin-normal} at entry and the exponent $p$ may increase. To see this, take the limit of $U_i^{-1}\ehat_k\vb(l_i,x_*)$ for each fixed field, as in the proof of Lemma~\ref{lem:lamantin-normal}. Its successive differences through the free ends are rapidly decreasing, and so is the tail by the count. The differentiated constraint puts each limit in $p_*^\perp$, spanned by $N,p_*$. Form their linear combination using the limiting components of $E_i$, and denote its coefficient of $N$ by $\alpha_*$. The term in $U_i p_*$ costs $O_L(d_i^{-1}(1+\log d_i)^p)$ by the free velocity bound. Also $|U_iN|\lesssim(1+\log d_i)^p$ since $N$ is unit tangent at $\Gamma(\tau(l_i))$ and the folded position has polylogarithmic size by~\eqref{eq:lamantin-common-phase}. This justifies replacing the field by its limit. Finally $G(E_i\vb,E_i\vb)=Y\zeta_i$ up to a rapidly decreasing error by~\eqref{eq:three-angle-flight} and the differentiated constraint. Taking the limit proves the two bounds for $|\alpha_*|$.

\vskip.2cm
\noindent{\bf 2.} \emph{Orientation before folding.}
The chart with forward endpoint $[a_j;a_{j+1},\ldots]$ is obtained by subtracting $m$, inverting by $z\mapsto1/\bar z$, and repeating subtraction and inversion until the $j$-th inversion. Thus its orientation is $(-1)^j$. The horizontal velocity is positive on the large semicircle in this chart, since the transformed starting abscissa is bounded and the forward endpoint is large and positive. Write $h$ for the chart height at $\tau(l_i)$. In the metric $(dx^2+dh^2)/h^2$, rotation of a unit tangent through $\pi/2$ in the positive direction changes $(x',h')$ into $(-h',x')$. Therefore the height derivative along $N$ in this chart is $(-1)^j x'=(-1)^j h^2/A_j$. The vertical reflections needed to put the entrance strip into the chamber leave this height derivative unchanged.

For a unit point $p$ in that strip, using its folded abscissa $x$ we have
\begin{equation*}
 2p_{\rm tot}+p^1=\sqrt2\,h+\frac{2(1-x+x^2)+x}{\sqrt2\,h}.
\end{equation*}
At the comparison point the abscissa in the strip chosen by the actual entrance is bounded, even if the ray and the entrance lie on opposite sides of its boundary, by the horizontal error in Lemma~\ref{lem:lamantin-cusp-mass}. The derivative of the second term along a unit tangent is $O(1)$, since both coordinate derivatives along the tangent have modulus at most $h$. Applying this linear form to~\eqref{eq:lamantin-signed-transverse} gives
\bel{eq:lamantin-correction-sign}
 E_i \mathfrak h_i(x_*)=(-1)^j\sqrt2\,\alpha_*\,\frac{h^2}{A_j}
     +O(|\alpha_*|)+O_L\bigl(d_i^{-1}(1+\log d_i)^p\bigr).
\ee

\vskip.2cm
\noindent{\bf 3.} \emph{Excursions of both parities.}
The proof of~\eqref{eq:lamantin-record-lower} applies separately to the even and odd indices. Indeed $1/(V_j f_j^3)$ is nonincreasing, so divergence of its sum implies divergence on both parities. In the conditional probability argument set the probabilities to zero on the omitted parity. For each of the two resulting sequences use the interval of~\eqref{eq:lamantin-balance}. It contains entrances of walls $1,2$ by~\eqref{eq:lamantin-growth-lower}, and the height at each such entrance is comparable to the height used there. Thus $h^2/A_j\gtrsim A_j^{1/3}V_j^{2/3}$ while $F_\gamma(B_i)W(B_i,l_i)\lesssim_{L,\xi,\gamma} f_j V_j$ by~\eqref{eq:lamantin-mass-history}. Since $L$ is fixed, the errors in~\eqref{eq:lamantin-correction-sign} are negligible compared with the leading term. This gives both limits in~\eqref{eq:lamantin-correction-size}. On the subsequence with $E_i \mathfrak h_i$ opposite in sign to $H_i$, the modulus of the corrected product is at least $|E_i \mathfrak h_i|/2$, proving the last conclusion.
\end{proof}

\paragraph{Growth required of the incoming derivatives.}
The same calculation tests the simultaneous use of the product and derivative bounds on an infinite history. Here the signs are useful even when one has no information on the sign of $H_i$. Set
\bel{eq:lamantin-join-short}
 \mathcal B_i=e_i-E_i s_i-(E_{i+1}-E_i)\mathfrak h_{i+1}.
\ee
This part of the remainder in~\eqref{eq:lamantin-join-remainder} does not include the derivative of the carried logarithm.

\begin{corollary}[A restriction on simultaneous bounds at entry]\label{cor:lamantin-forced}
Assume the hypotheses of Proposition~\ref{prop:lamantin-orientation} on infinite histories and $\sum_i|\mathcal B_i(x_*)|<+\infty$. Suppose the actual product satisfies, for all sufficiently late entrances,
\bel{eq:lamantin-upper-test}
 |H_i(x_*)|\leq C\,F_{1/3}(B_i) W(B_i,l_i)/B_L .
\ee
Then, almost everywhere on these histories, the sequence
\bel{eq:lamantin-forced}
 \frac{B_L\,E_iG_i(x_*)}{d_i F_{1/3}(B_i)}
\ee
has upper limit $+\infty$ and lower limit $-\infty$. In particular the bound for the first derivative in~\eqref{eq:three-block-jets} and~\eqref{eq:lamantin-upper-test} cannot both persist on a set of positive initial measure under the stated assumptions.
\end{corollary}

\begin{proof}
\noindent{\bf 1.} \emph{Two points on one ascent.}
Work on the two sequences of indices in Step~{\bf 3} of Proposition~\ref{prop:lamantin-orientation} with $\gamma=1/3$. Put $A=A_j$ and fix a sufficiently large constant $q_0$. On the ascent take the full time intervals containing the points of heights
\begin{equation*}
 h_-=\sqrt{q_0 A},\qquad h_+=(A^2 V_j)^{1/3},\qquad
 Q_+=h_+^2/A .
\end{equation*}
The ratios $h_+/h_-$ and $A/h_+$ tend to infinity. By~\eqref{eq:lamantin-growth-lower} there are entrances $a,b$ in the two intervals, respectively. All entrances from $a$ through $b$ lie in the same high region, so no wall $3$ intervenes. On each intermediate interval, including the two ends, the number of entrances is $O(h^2/A)$ and $d_i|u_i|\lesssim h/A$ by~\eqref{eq:lamantin-speed-height}. Indeed $h^2/A$ is bounded below by a positive constant there, and the height is at most polylogarithmic in $d_i$. Geometric summation on the ascent gives
\bel{eq:lamantin-ascent-cost}
 \sum_{a\leq i<b} d_i |u_i|\lesssim h_+^3/A^2=V_j .
\ee
The denominator $W$ at either end is $O_{L,\xi}(V_j)$ by~\eqref{eq:lamantin-mass-history} and monotonicity. Throughout this portion $F_{1/3}(B_i)\lesssim_{L,\xi} f_j$.

\vskip.2cm
\noindent{\bf 2.} \emph{Keeping the velocity difference.}
Before subtracting the last term of~\eqref{eq:lamantin-join-value}, the defining residuals~\eqref{eq:lamantin-join-errors} give the exact identity
\bel{eq:lamantin-ascent-signed}
 \sum_{a\leq i<b}|u_i|E_iG_i
 =2(H_b-H_a)-E_b\mathfrak h_b+E_a\mathfrak h_a
       -\sum_{a\leq i<b}\mathcal B_i .
\ee
We have used $u_i<0$ at the center. By~\eqref{eq:lamantin-correction-sign} the initial correction is $O_L(1)$ and the final one has sign $(-1)^j\operatorname{sign}(\alpha_*)$ and modulus at least $c Q_+/B_L$. The two product values cost $O_{L,\xi}(f_j V_j/B_L)$ by~\eqref{eq:lamantin-upper-test}. Since $Q_+/(V_j f_j)\to\infty$, the right-hand side has the opposite sign to the final correction and modulus at least $c' Q_+/B_L$. Put $\varepsilon_j=-(-1)^j\operatorname{sign}(\alpha_*)$. The weights in~\eqref{eq:lamantin-ascent-cost} are nonnegative, so
\begin{equation*}
 \max_{a\leq i<b}\frac{B_L\,\varepsilon_j E_iG_i(x_*)}{d_i F_{1/3}(B_i)}
 \gtrsim_{L,\xi} \frac{Q_+}{V_j f_j}\longrightarrow\infty .
\end{equation*}
The two parities prove the conclusion. For fixed $L$ the first derivative bound in~\eqref{eq:three-block-jets} and the bounded frame would instead bound~\eqref{eq:lamantin-forced} by $C B_L/\sqrt L$.
\end{proof}

\paragraph{A larger level with summable probabilities.}
We next use only a direction measured by the time of a possible first contact. In particular we need neither an infinite extension of the stopped solution nor a common terminal direction for different shells. We keep the original ridge level and replace the second equality in~\eqref{eq:lamantin-stops} by $\mathcal N_\gamma(t)=\epsilon$.

\begin{proposition}[The probability of contact with the larger level]\label{prop:lamantin-relaxed}
Let $\gamma>1/3$, $\beta>2$ and $\epsilon>0$ be fixed. In dimension $3$, consider the prepared law and the centers of Theorem~\ref{thm:lamantin-growing}. Stop the pointed developments on the doubled balls in the billiard-time gauge at the two levels just specified, allowing also an earlier auxiliary stop. Assume that the passage and comparison hypotheses of Lemma~\ref{lem:lamantin-cusp-mass} hold up to the stop and that the estimate~\eqref{eq:lamantin-arc} holds for the shells reached up to this stop, with a uniform constant. Let $\mathcal E_{{\rm n},\gamma}$ and $\mathcal E_{{\rm r},\gamma}$ denote first contacts with the count and ridge levels, respectively, including ties. For all sufficiently large $L$, one has
\bel{eq:lamantin-relaxed-prob}
 \mathbb P(\mathcal E_{{\rm n},\gamma})\lesssim_{\epsilon,\gamma}
 (1+\log B_L)^{1-3\gamma},\qquad
 \mathbb P(\mathcal E_{{\rm r},\gamma})\lesssim_\beta(\log L)^{1-\beta/2}.
\ee
The estimate does not include the probability of an earlier auxiliary stop.
\end{proposition}

\begin{proof}
\noindent{\bf 1.} \emph{What a contact forces on the preceding intervals.}
Fix the center and assign a count contact to the radial shell $[D,2D)$ containing it. We use its direction $\omega_D$ for the entire history through contact. The time interval $I_B$ reaching the level contains the contact in its closure, because its denominator is fixed when the interval starts and its numerator is constant after it ends. As $N_B\geq\epsilon B_L$, Lemma~\ref{lem:lamantin-cusp-mass} puts the contact high in a cusp with $Q=h^2/A\gtrsim\epsilon B_L$ at the contact itself. Indeed the height varies by at most a fixed factor on the interval. This also excludes the first two intervals starting at the initial slice, where the height is bounded by compactness.

Suppose first that this is chart $j\geq1$. We have
\bel{eq:lamantin-previous}
 W(B,t)\gtrsim V_j^*,\qquad W(B,t)\gtrsim h^3/A^2,\qquad
 F_\gamma(B)\gtrsim_\gamma f_j .
\ee
For the first inequality take any earlier digit above a sufficiently large fixed constant. Its peak belongs to an earlier time interval by the ordering of the charts. More precisely, the distance from that peak to the complement of its region of height greater than one is $\log A_i$. For a large digit the full interval containing the peak therefore precedes $I_B$, and is itself preceded by the initial slice since the starting heights in all charts are uniformly bounded. Its mass is at least $c A_i$ by~\eqref{eq:lamantin-growth-lower}. Smaller digits are covered by $B_L$. For the second inequality use the full interval immediately preceding $I_B$. Its height is comparable to $h$, so its $Q$ is large and~\eqref{eq:lamantin-growth-lower} applies again. The last inequality follows from $\tau\geq c j-C$ and~\eqref{eq:lamantin-common-phase}.

\vskip.2cm
\noindent{\bf 2.} \emph{The range of possible contact heights.}
Combining~\eqref{eq:lamantin-growth-upper} and~\eqref{eq:lamantin-previous} with $N_B=\epsilon F_\gamma(B) W(B,t)$ gives
\bel{eq:lamantin-height-band}
 c_{\epsilon,\gamma}\sqrt{A V_j^* f_j}\leq h
 \leq C_{\epsilon,\gamma}\frac{A}{f_j},\qquad
 a_j\geq c'_{\epsilon,\gamma} V_j^* f_j^3 .
\ee
The first bound uses the earlier peaks. The second uses only the preceding interval on this visit. Both are needed for the third power of $f_j$.

For a fixed direction, the height range~\eqref{eq:lamantin-height-band} gives at most two parameter intervals of total length at most
\begin{equation*}
 C_{\epsilon,\gamma}\Bigl(1+\log^+\frac{a_j}{V_j^*f_j^3}\Bigr).
\end{equation*}
Indeed $|\tau-\tau_j|$ differs from $\log(A/h)$ by at most $\log 2$. At contact $|\tau-\log(D/L)|\leq C$. Enlarging each parameter interval by this uniform constant therefore gives the same bound, up to a constant factor, for the number of possible dyadic radial shells. In the original chart the same argument applies with $V_j^*=B_L$, $f_j=1$ and $a_j$ replaced by $1+|m|$. Its integrated cost is $O_\epsilon(B_L^{-1})$ since the angular probability of $1+|m|\geq u$ is at most $C/u$.

\vskip.2cm
\noindent{\bf 3.} \emph{Summing with respect to angular measure.}
For each shell take the Borel set of directions for which one of these enlarged intervals contains $\log(D/L)$ and the corresponding digit meets the lower bound. On a contact in this shell its measured direction belongs to that set, up to a null set. The angular domination bounds the probability by a uniform constant times the angular measure of the set. We sum these measures by integrating the number of possible shells for each fixed direction. Estimate~\eqref{eq:lamantin-record-upper} proves the first inequality in~\eqref{eq:lamantin-relaxed-prob}. This interchange uses the same reference measure at $P_y$ in every shell. We sum the angular measures of sets of directions even though the direction measured on a given solution may change from shell to shell. No independence is used.

The ridge estimate follows from~\eqref{eq:lamantin-common-phase} by folding and applying the cone bound~\eqref{eq:log-cone-angle}, exactly as in Step~{\bf 2} of Theorem~\ref{thm:lamantin-growing}. Integrating the two bounds over the centers proves the result.
\end{proof}

\paragraph{The loss of radius due to first derivatives.}
We give one consequence of the larger level for the analytic estimates. Summing the upper bound for the count separately over the dyadic time intervals in Section~\ref{subsec:lamantin-log-window} would introduce a factor $\log\ell$. We can avoid this loss by following the height during each visit. This matters when exponentiating the resulting estimate.

\begin{proposition}[First derivatives over several time scales]\label{prop:lamantin-multiscale}
Use the passage and comparison assumptions of Lemma~\ref{lem:lamantin-cusp-mass} through a finite observation, with $\mathcal N_\gamma\leq\epsilon$, $\gamma\geq0$. Write $D$ for the last time scale $2+t$, $\ell=1+\log D$ and take a fixed $b_0>0$ with $L^8\leq D/\ell^{b_0}$. On the dyadic intervals meeting $[D/\ell^{b_0},D]$ in the variable $2+t$, suppose $W(B,t)\gtrsim\sqrt\ell$ on occupied intervals, as in the radial estimate used in Lemma~\ref{lem:lamantin-linear-cost}. One then has
\bel{eq:lamantin-window-count}
 \sum_B\frac{n_B(t)}{W(B,t)}\lesssim_{\epsilon,\gamma,b_0} (1+\log\ell)^\gamma .
\ee
Here one assumes the count comparison~\eqref{eq:lamantin-count-compare}. In the setting of Lemma~\ref{lem:lamantin-linear-cost}, assume its entrance numerator bound, the multiplier estimate~\eqref{eq:lamantin-all-first} and the product bound
\bel{eq:lamantin-window-product}
 \nu_h\gtrsim\ell^{-a}W(B,t)/B_L\qquad (h\in\mathcal J,\ h<m,\ 2+l_h\in[B,2B))
\ee
for some fixed $0\leq a<1$. Then for every fixed $\beta>2$ one has
\bel{eq:lamantin-window-linear}
 \sum_{\substack{h\in\mathcal J\\h<m}}\log\Bigl(1+\frac{A_h}{2\nu_h}\Bigr)
 \lesssim \ell^a(1+\log\ell)^\gamma=o(\ell).
\ee
In particular, for $a=0$ and $1/3<\gamma<1$ the product of these multipliers is at most $\ell^{o(1)}$.
\end{proposition}

\begin{proof}
\noindent{\bf 1.} \emph{The number of high visits.}
Use the direction at the last radial shell throughout the interval. Its length in the parameter of~\eqref{eq:lamantin-common-phase} is $O_{b_0}(1+\log\ell)$. Discard the at most two partly observed end intervals at a cost $O(1+F_\gamma(D))$ by the count hypothesis and~\eqref{eq:lamantin-count-compare}. On full intervals with folded height at most $\ell^{1/4}$, the count is $O(1+\ell^{1/4})$ by~\eqref{eq:lamantin-growth-upper}, since $Q\leq h$. Their total contribution is $O(\ell^{-1/4}(1+\log\ell))$. Two points at heights at least $\ell^{1/4}$ in distinct visits are at distance at least $\tfrac12\log\ell$ along the ray. Indeed the ray must leave one region of height greater than one and enter another. A geodesic meets each such region in an interval. There are therefore only $O_{b_0}(1)$ visits left to consider.

\vskip.2cm
\noindent{\bf 2.} \emph{Summation during one ascent.}
Take the consecutive full intervals of one such visit, using the largest height $h_B$ on each. An interval containing the peak costs $O(1+F_\gamma(D))$ directly. On the ascending side put $Q_B=h_B^2/A$ and $P_B=h_B^3/A^2$. We may omit the part with $Q_B$ bounded by a fixed constant since its total cost is $O((1+\log\ell)/\sqrt\ell)$. For the remaining full intervals let $W_0$ denote the denominator $W$ at the first such interval. We have
\bel{eq:lamantin-window-mass}
 W(B,t)\asymp W_0+P_B .
\ee
For the upper bound sum~\eqref{eq:lamantin-growth-upper} backwards through the group. The terms equal to one cost $O(1+\log\ell)$ in the square, absorbed by $W_0^2\gtrsim\ell$ since the first remaining interval has large count and is occupied. The sum of $P_{B'}^2$ on the earlier part of the ascent is $O(P_B^2)$ by~\eqref{eq:lamantin-peak} and the lower bound for the parameter lengths. For the lower bound use the immediately preceding full interval, including when it precedes the group. Its height is comparable to $h_B$. Taking the fixed threshold for $Q_B$ sufficiently large,~\eqref{eq:lamantin-growth-lower} bounds its mass from below by $cP_B$. There is such a preceding interval since $D/\ell^{b_0}\geq L^8$ and $2+t_0\asymp L^2$.

For $P_B\leq W_0$ the sum of $Q_B/W_0$ is bounded by a constant times its last term. For $P_B>W_0$ the sum of $Q_B/P_B=A/h_B$ is bounded by a constant times its first term. Both statements follow from $h_B\asymp A\exp(-|\tau-\tau_j|)$ on this side of the peak, with the peak parameter of the current chart. At the indicated last or first interval the term is $O(F_\gamma(D))$ by~\eqref{eq:lamantin-window-mass}, the lower count estimate~\eqref{eq:lamantin-growth-lower} and the hypothesis on $\mathcal N_\gamma$. Thus~\eqref{eq:lamantin-window-mass} and $n_B\lesssim1+Q_B$ give the claimed bound on this ascent.

\vskip.2cm
\noindent{\bf 3.} \emph{Descent and first derivatives.}
On the descending side $W(B,t)\gtrsim A$ since an earlier full interval at height comparable to $A$ has mass at least $cA$. One may take the interval immediately before the one containing the peak, even if it is outside the chosen time range. If a high interval on the descent is observed, compactness of the starting set and the height of the peak ensure the existence of this earlier interval. Now $\sum_B Q_B/A=\sum_B h_B^2/A^2\lesssim1$ by geometric summation forwards. The bounded terms are covered as before. This proves~\eqref{eq:lamantin-window-count}. A vertical ray, if present, has constant abscissa in its terminal chart and bounded count there by the speed argument of Lemma~\ref{lem:lamantin-cusp-mass} with $1/A=0$.

Finally $\log(1+x)\leq x$ and~\eqref{eq:lamantin-all-first} bound the sum in~\eqref{eq:lamantin-window-linear} by
\begin{equation*}
 C\ell^a\sum_B\frac{n_B(t)}{W(B,t)}
       +C D^{-1/6}\ell^{C+a}.
\end{equation*}
For the second term we used $W(B,t)\geq B_L$ and the polylogarithmic count. Applying~\eqref{eq:lamantin-window-count} proves the estimate. When $a=0$ and $\gamma<1$ its right-hand side is $o(\log\ell)$, which gives the last conclusion.
\end{proof}

\paragraph{A sufficient deterministic estimate for the construction.}
Take $\gamma=1/2$. This choice gives a summable angular estimate and leaves the multiplicative loss due to first derivatives below every fixed power of $\ell$ under~\eqref{eq:lamantin-window-product} with $a=0$. Neither this product bound nor the higher derivative test~\eqref{eq:lamantin-quadratic} is required separately in the following reduction. We formulate the outstanding estimate directly for the active coefficient.

\begin{corollary}[Reduction to continuation up to the enlarged count level]\label{cor:lamantin-reduction}
In dimension $3$, let $1<s_{\rm seed}<s<2$, $\beta>2$ and use the preparation~\eqref{eq:lamantin-preparation}, the doubled balls and the billiard-time gauge of Theorem~\ref{thm:lamantin-growing}. Test $m(\va)\geq2\fsub(\vatot)$ and $\mathcal N_{1/2}\leq\epsilon$. For the comparison paths use the weaker levels $3\fsub/2$ and $2\epsilon$. Assume the following properties on every finite interval on which the weaker tests and the bootstrap estimates of Section~\ref{subsec:three-quadratic} hold.
\begin{enumerate}
\item The strict coefficient margins needed in Step~{\bf 1} of Proposition~\ref{prop:lamantin-concentration} persist, with the active coefficient tested during a passage. The free and single-wall estimates used in Lemma~\ref{lem:lamantin-cusp-mass} and the hypotheses on the data, rates and bootstrap bounds in Proposition~\ref{prop:three-first-only} hold with $\Xi_{\vS}=\deltab\hder$. For some fixed $\kappa_0>0$ the incoming first derivatives in~\eqref{eq:three-entry-log-first} satisfy
\bel{eq:lamantin-relaxed-entry}
 \Lambda_{i,1}=
 \|\ehat\log|C_i|\|_{G^\infty_{s,z(l_i)|K_i-2}(\Mcal_{l_i})}
 \leq C\widetilde t_i^{\,1-\kappa_0}
\ee
at every reached entrance, including the last one. In place of this power bound one may assume $\Lambda_{i,1}\leq C\widetilde t_i/\ell_i^{3+\beta+\eta}$ for a fixed $\eta>0$, or directly~\eqref{eq:three-weighted-first-only}, uniformly up to the weaker levels on all comparison paths.
\item The resulting nonlinear estimates give the strict bootstrap improvements and finite endpoint criterion of Theorem~\ref{thm:elephant-centers}, with the same continuous dependence and fixed-time variation estimates as in Steps~{\bf 2} and~{\bf 3} of Proposition~\ref{prop:lamantin-concentration}. In particular the fixed-time bound for the linearized solution~\eqref{eq:three-uniform-variation} is available on the comparison paths in the class of reference solutions used here.
\end{enumerate}
Then for any fixed $0<\alpha<1$ and sufficiently large $L$, one can choose a single original conditioned Gaussian law with positive probability of an infinite pointed rolling development on a set of centers of normalized volume greater than $\alpha$. Under the additional geometric hypotheses of Theorem~\ref{thm:elephant-observers} one obtains its conclusion for timelike observers.
\end{corollary}

\begin{proof}
\noindent{\bf 1.} \emph{The two nonlinear estimates.}
For~\eqref{eq:lamantin-relaxed-entry}, the estimate~\eqref{eq:three-entrance-dyadic} gives, with the sum over powers of $2$,
\bel{eq:lamantin-relaxed-sum}
 \sum_{l_i\leq t}\ell_i^2\mathfrak b_i U_i\Lambda_{i,1}
\lesssim \sum_{D\gtrsim L^2}D^{-\kappa_0}(\log D)^{2+\beta}=o_L(1).
\ee
For the logarithmic alternative the summand is bounded by $C(\log D)^{-1-\eta}$. In either case we obtain~\eqref{eq:three-weighted-first-only}. By the implication following~\eqref{eq:three-weighted-first-only}, this gives both estimates in~\eqref{eq:three-profile-budgets}. No exit of the last passage was used. The nonlinear continuation proposition and the stated bootstrap improvements now give regular histories through the weaker levels on each finite slab. The passage from the center to the doubled ball, the strict lateral speed and the trace at a change of cutoff are as in Step~{\bf 1} of Proposition~\ref{prop:lamantin-concentration}.

\vskip.2cm
\noindent{\bf 2.} \emph{The comparison paths.}
At each fixed $B$ the derivative of the normalized count with respect to the two integrals $N_B,\mathcal V^{\rm int}$ acquires only the factor $1/F_{1/2}(B)\leq1$ relative to the old test. The gap between the two normalized count levels is still $\epsilon$. The maximum over dyadic intervals preserves the same Lipschitz bound, including at a change of the maximizing interval. Thus the proof of Steps~{\bf 2}--{\bf 4} of Proposition~\ref{prop:lamantin-concentration} applies using the variation hypothesis. In particular Lemma~\ref{lem:elephant-buffer} still applies with $2\delta<b<1/3$. It gives~\eqref{eq:lamantin-arc} for the new stop without requiring identical reflection sequences along the paths.

\vskip.2cm
\noindent{\bf 3.} \emph{A single law.}
There is now no auxiliary stop. By Proposition~\ref{prop:lamantin-relaxed} the probability of any finite first contact is at most
\bel{eq:lamantin-relaxed-final}
 C_{\epsilon,\beta}\bigl((\log L)^{1-\beta/2}+(1+\log B_L)^{-1/2}\bigr).
\ee
Choose $L$ once so that this is less than $1-\alpha$. Apply the selection and overlap argument of Theorem~\ref{thm:elephant-centers} to this same law at all times, followed under the stated geometric assumptions by Theorem~\ref{thm:elephant-observers}.
\end{proof}

\paragraph{Scope of the reduction.}
Theorem~\ref{thm:lamantin-growing} gives the selection on a growing interval under the original hypotheses. The new estimate~\eqref{eq:lamantin-relaxed-final} is conditional on the estimates through the larger level. In particular, substituting the larger count into Corollary~\ref{cor:three-direction-count} would replace a required small constant by a quantity growing like $\sqrt{1+\log\ell}$. The comparison of first derivatives in~\eqref{eq:lamantin-window-linear} controls only one part of the change of radius. The missing estimates concern the actual product and the incoming logarithms, including the passage through a possible small value of the predicted product. They must be uniform on the weaker comparison paths as well as on the selected histories.

\subsection{The velocity derivative and the two incoming wall coefficients}
\label{subsec:lamantin-two-terms}

We now return to the two terms in the derivative of the quotient in~\eqref{mylocvars}. At a completed reflection the derivative of the normal speed contributes a difference of velocity derivatives. The derivative of the active logarithm is multiplied by the normal speed itself. We will sum the first differences with their signs and measure the second contribution by the sum of the weighted speeds. This gives a test on the whole history which does not require the upper bound~\eqref{eq:lamantin-upper-test} on the product. We will also use this separation to test the individual coefficients at the end of a passage.

\paragraph{Summation from a fixed entrance.}
Number the entrances at walls $1,2$ starting at any sufficiently late entrance, including the transfers at wall $3$ in the intervening intervals. Write $G_i=\log|C_i|$, $H_i=(ST)(l_i)/4$, $\mathfrak h_i=(2\vbtot+\vb^1)(l_i)$ and $E_i=\ve_3(l_i)$ as in~\eqref{eq:lamantin-join-errors}. All derivatives are taken at fixed times before evaluation at $x_*$. For an entrance $b$ with no exit yet observed, the identity~\eqref{eq:lamantin-ascent-signed} gives
\bel{eq:lamantin-two-terms}
 2H_b=2H_1-E_1\mathfrak h_1+E_b\mathfrak h_b
       +\sum_{i<b}|u_i|E_iG_i+\sum_{i<b}\mathcal B_i .
\ee
Here $\mathcal B_i$ is given by~\eqref{eq:lamantin-join-short}. In particular the derivative of the active logarithm at $b$ is absent. The normalization follows directly from the transfer of the two coefficients. At wall $1$ the spatial part of $\Delta S$ is $2E_i(u_i/T)$ and the protected coefficient is $T=2C_i$. Multiplying by $T/2$ gives $E_i u_i-u_i E_iG_i$ in $2\Delta H$. The computation at wall $2$ interchanges $S$ and $T$.

\begin{lemma}[The remainder in the sum of velocity differences]\label{lem:lamantin-summable-algebraic}
Let $n=3$. Assume the radial bounds and polylogarithmic count of Lemma~\ref{lem:lamantin-cusp-mass}, the free flight and single-wall transfers~\eqref{eq:three-transfer-table} with rapidly decreasing errors, and the velocity reflection law through one spatial derivative at fixed times. At free ends assume that the frame is bounded and the shear, torsion, first spatial derivatives of the velocity and inverses of the active coefficients are bounded by a fixed power of $1+\log d$, where $d=\rho$. Assume polynomial bounds on the derivatives in the discarded terms. Then, for some fixed $p$, one has
\bel{eq:lamantin-algebraic-tail}
 \sum_{a\leq i<b}|\mathcal B_i(x_*)|\lesssim
             d_a^{-1}(1+\log d_a)^p
\ee
uniformly in $b$. Only the derivatives of the velocity and the discarded terms enter these assumptions on derivatives.
\end{lemma}

\begin{proof}
At walls $1,2$ the change of $\mathfrak h$ is $u_i$ up to a rapidly decreasing error through one derivative. The field $E$ is preserved to this accuracy. Hence the spatial part of the transfer just computed cancels in $2\Delta H-\Delta(E\mathfrak h)-|u_i|E_iG_i$. Each remaining algebraic term in~\eqref{eq:three-transfer-table} contains at least one factor $I=-u_i/C_i$ and costs at most $C d_i^{-1}(1+\log d_i)^p$, since $d_i|u_i|$ is bounded at a switching height. At a passage at wall $3$, $\mathfrak h$ is unchanged by the velocity reflection. The product changes by $-I\vS_1{}^3 T/4$ and the field $E$ by $I\ve_2$ up to rapidly decreasing errors. Thus $2\Delta H-\Delta(E\mathfrak h)$ has the same bound at the radius of that passage. We sum these changes and the free errors between consecutive listed entrances. Their signed sum is precisely $\mathcal B_i$, by~\eqref{eq:lamantin-join-errors} and~\eqref{eq:lamantin-join-short}. This use of the moving field does not multiply an early frame increment by a derivative at a much later time. Summing the absolute bounds over doubled radial intervals gives~\eqref{eq:lamantin-algebraic-tail}.
\end{proof}

\paragraph{The sum of all earlier speeds.}
In~\eqref{eq:lamantin-mass-history} we used the square sum of the preceding masses. For~\eqref{eq:lamantin-two-terms} we need their sum. We keep the notation of Lemma~\ref{lem:lamantin-height} for the continued fraction digits and the heights of the peaks. Set
\bel{eq:lamantin-additive-size}
 \Sigma_j=B_L+\sum_{1\leq i<j}a_i,\qquad
 \psi(B)=\bigl(1+\log(1+\log(1+\log B))\bigr)^{1/3},\qquad
 g_j=1+\log(1+\log j).
\ee
The third logarithm occurs because the first moment of a digit truncated at $u$ grows like $\log u$.

\begin{lemma}[Large digits compared with the sum of all earlier digits]\label{lem:lamantin-additive-digits}
For each fixed $B_L\geq2$, for almost every direction at $P$ and on each parity separately one has
\bel{eq:lamantin-additive-digits}
 \limsup_{j\to\infty}\frac{a_j}{\Sigma_j g_j}=\infty .
\ee
\end{lemma}

\begin{proof}
As in Lemma~\ref{lem:lamantin-digits}, work first with Lebesgue measure on the fractional part of the endpoint. Given the first $j-1$ digits, set $v=\Sigma_j$. The conditional tail estimate~\eqref{eq:lamantin-digit-tail} gives
\begin{equation*}
 \mathbb E\bigl(\log(\Sigma_{j+1}/\Sigma_j)\mid\mathcal F_{j-1}\bigr)
 \leq\int_0^\infty \frac{\min(1,C/u)}{v+u}\,du
 \lesssim \frac{1+\log v}{v}.
\end{equation*}
The function $x\mapsto\log(1+\log(1+x))$ is increasing and concave on $[0,\infty)$. Applying its tangent bound at $x=\log v$ shows that the conditional expectation of the increment of $\log(1+\log(1+\log\Sigma_j))$ is at most
\begin{equation*}
 \frac{C}{\Sigma_j\bigl(1+\log(1+\log\Sigma_j)\bigr)} .
\end{equation*}
The increments are nonnegative and their sum diverges since $\Sigma_j\geq j$. By the stopped expectation argument in Step~{\bf 3} of Lemma~\ref{lem:lamantin-digits} these upper bounds have divergent sum almost surely. Thus $\sum_j1/(\Sigma_j g_j)$ diverges. Its terms decrease, so both parity sums diverge. For every integer $k\geq1$ the conditional probability of $a_j\geq k\Sigma_j g_j$ is at least $c/(k\Sigma_j g_j)$. The no-occurrence estimate in the same step applies on each parity. Finally the angular law is absolutely continuous in the fractional part of the endpoint.
\end{proof}

\begin{lemma}[Accumulated normal speed up to a high point on the ascent]\label{lem:lamantin-additive-speed}
On an infinite history satisfying the hypotheses of Lemma~\ref{lem:lamantin-cusp-mass}, suppose that the limiting direction satisfies~\eqref{eq:lamantin-additive-digits} and $a_j\leq j^2$ eventually. For the indices along which $a_j/(\Sigma_j g_j)\to\infty$, put
\bel{eq:lamantin-additive-height}
 h_j^*=(A_j^2\Sigma_j)^{1/3},\qquad
 Q_j^*=(h_j^*)^2/A_j=A_j^{1/3}\Sigma_j^{2/3}.
\ee
The dyadic time interval containing this height on the ascent contains entrances at walls $1,2$. At any such entrance $b$ one has, for all sufficiently large selected indices,
\bel{eq:lamantin-additive-speed}
 \sum_{i<b}d_i|u_i|\lesssim_{L,\xi}\Sigma_j,\qquad
 \psi(B_b)\lesssim_{L,\xi}g_j^{1/3},\qquad
 \frac{Q_j^*}{\Sigma_j g_j^{1/3}}\longrightarrow\infty .
\ee
\end{lemma}

\begin{proof}
The ratio $h_j^*/A_j$ tends to zero, so the interval is wholly on the ascent. Its height is comparable to $h_j^*$ and its count tends to infinity by~\eqref{eq:lamantin-growth-lower}. To sum the incoming speeds we use the entrance estimates in Steps~{\bf 2} and~{\bf 3} of Lemma~\ref{lem:lamantin-cusp-mass} directly. On an interval of chart height $h$ and peak $A$ the sum of $d_i|u_i|$ is bounded by $C(1+h^3/A^2)$, also if we take just a prefix. Indeed the count is $O(1+h^2/A)$, each speed after multiplication by $d_i$ costs $O(h/A)$ up to $O(d_i^{-2/3})$, and $h\leq A$. In the bounded part the sum is $O(1)$.

For an earlier high visit the terms $h^3/A^2$ sum to $O(A)$ by the hyperbolic cosine formula~\eqref{eq:lamantin-peak}. On the present ascent they sum to $O((h_j^*)^3/A_j^2)=O(\Sigma_j)$. The original chart costs $O_\xi(1)$. The bounded contributions cost $O(1+\tau_j)$, where
\begin{equation*}
 \tau_j\leq C_\xi+C\log j+C\sum_{i<j}\log(1+a_i)
      \lesssim_\xi \Sigma_j
\end{equation*}
by~\eqref{eq:lamantin-time-peak} and the eventual digit bound. This proves the first inequality. Also $\tau_j\lesssim_\xi j\log(2+j)$, hence $\log B_b\lesssim_{L,\xi}j\log(2+j)$ by~\eqref{eq:lamantin-common-phase}. This gives the second inequality. The quotient in the last assertion is $(A_j/(\Sigma_j g_j))^{1/3}$.
\end{proof}

\paragraph{A restriction without any upper bound on the product.}
The next result distinguishes two ways in which the estimates valid up to the original count level may cease to hold. The first is a loss in the derivatives of the incoming logarithms. The second is a change of sign of the product at free entrances. A sign change between two such observations is compatible with a zero of the inactive factor inside a bounce.

\begin{theorem}[Incoming derivatives or changes of sign of the product]\label{thm:lamantin-two-alternatives}
In dimension $3$, fix $L$ and the law of Proposition~\ref{prop:lamantin-direction}. Consider a measurable family of infinite pointed histories on the doubled balls in the billiard-time gauge, with the comparison, angular domination, frame and differentiated velocity assumptions of Proposition~\ref{prop:lamantin-orientation}. Assume $\sum_i|\mathcal B_i(x_*)|<+\infty$, for instance under the hypotheses of Lemma~\ref{lem:lamantin-summable-algebraic}. No count level is imposed. Almost everywhere for the restriction of the initial law to this family the following conclusions hold.
\begin{enumerate}
\item If $\varepsilon H_i(x_*)\geq0$ eventually for $\varepsilon\in\{1,-1\}$, one has
\bel{eq:lamantin-one-sided}
 \limsup_{i\to\infty}
 \frac{\varepsilon B_L E_iG_i(x_*)}{d_i\psi(B_i)}=+\infty .
\ee
\item If $|E_iG_i(x_*)|\lesssim_L d_i\psi(B_i)$ at all sufficiently late entrances, then along the two sequences of ascents of Lemma~\ref{lem:lamantin-additive-speed} one has
\bel{eq:lamantin-two-signs}
 2H_b(x_*)=E_b\mathfrak h_b(x_*)+o(Q_j^*/B_L)
 \quad\text{as }j\longrightarrow\infty\text{ with }L\text{ fixed}.
\ee
Here the remainder divided by $Q_j^*/B_L$ tends to zero along the history. In particular $H_b$ takes arbitrarily large positive and negative values.
\end{enumerate}
\end{theorem}

\begin{proof}
\noindent{\bf 1.} \emph{The two orientations.}
By the limiting angular domination in Step~{\bf 1} of Theorem~\ref{thm:lamantin-stop-finite}, Lemma~\ref{lem:lamantin-additive-digits} and the eventual bound $a_j\leq j^2$ hold almost everywhere on these histories. Apply Lemma~\ref{lem:lamantin-additive-speed} on both parities. The calculation of the normal in~\eqref{eq:lamantin-correction-sign} gives at the chosen entrances
\bel{eq:lamantin-large-projection}
 \operatorname{sign}(E_b\mathfrak h_b)=(-1)^j\operatorname{sign}(\alpha_*),
 \qquad |E_b\mathfrak h_b|\gtrsim Q_j^*/B_L .
\ee
The estimate uses the actual height at $b$, comparable to $h_j^*$.

\vskip.2cm
\noindent{\bf 2.} \emph{The sum containing the derivative of the logarithm.}
Suppose first that $\varepsilon H_i\geq0$ eventually. Choose the parity on which $\varepsilon E_b\mathfrak h_b<0$. Evaluate~\eqref{eq:lamantin-two-terms} at $x_*$ and multiply by $\varepsilon$. The initial term and the sum of remainders are bounded for this history. For all sufficiently large selected $j$ we obtain
\begin{equation*}
 \sum_{i<b}|u_i|\varepsilon E_iG_i\geq cQ_j^*/B_L .
\end{equation*}
Removing any fixed initial segment changes the sum by a bounded amount. The sum of the weights $d_i|u_i|\psi(B_i)$ through $b-1$ is at most $C_{L,\xi}\Sigma_j g_j^{1/3}$ by monotonicity and~\eqref{eq:lamantin-additive-speed}. Division by this bound proves~\eqref{eq:lamantin-one-sided}. In the second case the absolute value of the logarithmic sum in~\eqref{eq:lamantin-two-terms} is itself $O_{L,\xi}(\Sigma_j g_j^{1/3})=o(Q_j^*/B_L)$ for fixed $L$. This proves~\eqref{eq:lamantin-two-signs} on both parities.
\end{proof}

\paragraph{Consequences for the bounds in Part~II.}
Under the preceding hypotheses the first derivative bound and the lower bound on $|ST|$ in~\eqref{eq:three-block-jets} cannot both persist on a set of infinite histories of positive initial measure for sufficiently large $L$, provided the transfer estimates below are uniform. We give the quantitative bound since it concerns the size of the product where its sign changes.

\begin{corollary}[Size of the product at a change of sign]\label{cor:lamantin-close-zero}
Under the hypotheses of Theorem~\ref{thm:lamantin-two-alternatives}, assume the estimates of Lemma~\ref{lem:lamantin-summable-algebraic} and the uniform bound $|E_iG_i(x_*)|\leq C d_i/\sqrt L$. Then almost everywhere on this family,
\bel{eq:lamantin-close-zero}
 \liminf_{i\to\infty}|H_i(x_*)|\lesssim L^{-1/2}.
\ee
The implied constant is independent of $L$ under the uniform initial and comparison bounds. Thus, for sufficiently large $L$, one cannot combine the first derivative estimate in~\eqref{eq:three-block-jets} with a positive lower bound independent of $L$ on the moduli of both factors at all late free entrances.
\end{corollary}

\begin{proof}
At the entrance $i$ let $w$ be the incoming wall form. The norm of $w$ in the frame at $\va(l_i)/d_i$ is bounded, since its Lorentzian squared norm is two and its value at this point is $O(d_i^{-2/3})$. By~\eqref{eq:lamantin-common-phase} the vector $U_iN$ has bounded components in the same frame. Consequently~\eqref{eq:lamantin-signed-transverse} gives $|E_i u_i|\lesssim B_L^{-1}+o(1)$ as $i\to\infty$ for fixed $L$. At the same entrance $d_i|u_i|\lesssim1$, by the free velocity comparison in Lemma~\ref{lem:lamantin-cusp-mass}. The algebraic terms at walls $1,2$ and the intervening changes at wall $3$ have vanishing tails by the proof of Lemma~\ref{lem:lamantin-summable-algebraic}. Hence
\begin{equation*}
 2|H_{i+1}-H_i|\leq |E_i u_i|+|u_i|\,|E_iG_i|+o(1)
      \lesssim B_L^{-1}+L^{-1/2}+o(1).
\end{equation*}
Theorem~\ref{thm:lamantin-two-alternatives} gives infinitely many sign changes or zeros. For a pair of opposite signs the sum of the two moduli equals the modulus of the difference. Since $B_L\geq L$, this proves~\eqref{eq:lamantin-close-zero}.
\end{proof}

The conclusion concerns a fixed lower bound. It does not exclude the decreasing margins allowed by~\eqref{eq:rolling-coefficients}. At the same time the loss in~\eqref{eq:lamantin-one-sided} is consistent with the first derivative test~\eqref{eq:lamantin-relaxed-entry} for $0<\kappa_0<1/2$. We must allow the incoming derivative to grow when using a sign-preserving argument.

\paragraph{A second derivative forced by three successive passages.}
The separation in~\eqref{mylocvars} also constrains a choice of weights in which the same radius is used to estimate the active logarithm and to sum the cost of one derivative. We first give a local calculation which is independent of the sign of the product. We write $|\ehat^k f|$ for the sum over ordered derivatives at the reference point. In this calculation $\ell_i=\log l_i$.

\begin{proposition}[The second derivative of the logarithm at the middle entrance]\label{prop:lamantin-middle-jet}
Fix $L$ and the preparation of Proposition~\ref{prop:lamantin-direction}. Consider a sequence of triples of consecutive passages $1,2,1$ or $2,1,2$ on the reference line of a pointed development in dimension $3$. Denote their indices by $i-1,i,i+1$, assume $d_i\to\infty$ and $2+l_{i\pm1}\asymp 2+l_i\asymp d_i^2$, and require only the entrance of the last passage. Assume the following estimates at fixed times.
\begin{enumerate}
\item The completed transfers of~\eqref{eq:three-transfer-table}, with $I=-u_i/C_i$ at reflected exits, and the free flights hold through one derivative with rapidly decreasing errors. The frame, the three incoming coefficients and their inverses, the shear and torsion, and the first velocity derivatives have the bounds of Lemma~\ref{lem:lamantin-summable-algebraic} at the indicated entrances.
\item The entrance speed satisfies~\eqref{eq:three-log-speed}, and the projection~\eqref{eq:three-transverse-second} holds for any two fixed frame directions with a polylogarithmic remainder. One has $Y_i\asymp1$ and $G(E_i\vb,E_i\vb)/Y_i=\zeta_i$ up to a rapidly decreasing error, with $\zeta_i\asymp B_L^{-2}$.
\item At the middle entrance, with $P^k$ the components of $E_i$ in the fixed frame, assume for some fixed $p$ that
\bel{eq:lamantin-middle-low}
 |\ehat P|\lesssim_L d_i^{2/3}\ell_i^p,\qquad
 |\ehat\vT|\lesssim_L d_i^{5/3}\ell_i^p .
\ee
\end{enumerate}
Set $X=\sum_k P^k(x_*)\ehat_k$. If, for some $\eta>0$, one has
\bel{eq:lamantin-middle-small}
 \max_{j=i-1,i,i+1}|\ehat G_j|\lesssim_L d_i^{1-\eta},
\ee
then the derivative at the middle entrance satisfies
\bel{eq:lamantin-middle-jet}
 X^2 G_i=-(l_i-t_0)\zeta_i+O_L\bigl(d_i^{2-\min(\eta,1/3)}\ell_i^{p'}\bigr)
\ee
for some fixed $p'$. In particular $X^2G_i<0$ and $|X^2G_i|\gtrsim d_i^2/B_L^2$ for all sufficiently late triples at fixed $L$.
\end{proposition}

The first estimate in~\eqref{eq:lamantin-middle-low} follows from the differentiated frame bound~\eqref{eq:three-frame-derivative} if $|\ehat C_j|\lesssim_L d_j^{5/3}\ell_j^p$ on the preceding entrances with the logarithmic count. Indeed $|u_j|\lesssim d_j^{-1}$ and the sum over dyadic intervals is then bounded by the last power times a power of $\ell_i$. The estimate on $\ehat\vT$ in the calculation below is needed only for the torsion terms outside the derivative of the quotient.

\begin{proof}
\noindent{\bf 1.} \emph{The signed difference of the outer values.}
Write $Z=S/2$ if $A_i=1$ and $Z=T/2$ if $A_i=2$. This coefficient is protected during passage $i-1$ and is active again at $i+1$. In the completed formula of~\autoref{lem:partial-product-three}, differentiating $E_i I_i(r_i)$ once uses two derivatives of the error in replacing $I_i(r_i)$ by $-u_i/C_i$. These are controlled at fixed times by~\eqref{eq:second-free-defects}. A derivative of the components of $E_i$ costs only the polynomial factor in~\eqref{eq:lamantin-middle-low}. Thus, with $I=-u_i/C_i$, the transfer table gives through one derivative, up to rapidly decreasing errors,
\bel{eq:lamantin-outer-difference}
 2\bigl(Z(l_{i+1})-Z(l_{i-1})\bigr)
 = E_i(u_i/C_i)+I M+I^2 J .
\ee
Here $M=-(\vT^1{}_{13}-\vT^2{}_{23}+\vT_3)$ and $J=0$ at wall $1$, while $M=\vT^1{}_{13}-\vT^2{}_{23}$ and $J=-\vT^2{}_{13}$ at wall $2$. The left side after applying $X$ is $O_L(d_i^{1-\eta}\ell_i^{p'})$, since at the two outer entrances $XZ=Z\,XG_j$. The derivative of the algebraic terms is $O_L(d_i^{2/3}\ell_i^{p'})$, using $|XI|\lesssim_L\ell_i^{p'}$ and~\eqref{eq:lamantin-middle-low}. We may decrease $\eta$ to $\min(\eta,1/3)$.

\vskip.2cm
\noindent{\bf 2.} \emph{The two terms with two derivatives.}
The exact quotient rule at the center reads
\begin{equation*}
 C_i X E_i(u_i/C_i)
 = X E_i u_i-u_i X E_iG_i-(Xu_i)E_iG_i
       -(XG_i)(E_i u_i-u_i E_iG_i).
\end{equation*}
The last two terms are $O_L(d_i^{1-\eta}\ell_i^{p'})$. Replacing $X E_i$ by $X^2$ in the first two terms costs at most $C_Ld_i^{2/3}\ell_i^{p'}$ by the frame bound. For the velocity term, project~\eqref{eq:three-transverse-second} on the normal at entry. Its dual norm is bounded and $w_{A_i}\cdot\va(l_i)=\hsub(l_i)/3=O(d_i^{1/3})$. With $\va^\circ$ as in~\eqref{eq:three-angle-flight} we obtain
\begin{equation*}
 X^2u_i=-(l_i-t_0)u_i\zeta_i+O_L(d_i^{1/3}\ell_i^{p'}).
\end{equation*}
Substitution in the differentiated identity~\eqref{eq:lamantin-outer-difference} and division by $|u_i|\gtrsim d_i^{-1}\ell_i^{-3\beta/2}$ prove~\eqref{eq:lamantin-middle-jet} after increasing $p'$.
\end{proof}

\paragraph{The radius in a sum of absolute values.}
The test below concerns a specific way of bounding the transfers. The conclusion depends on estimating both derivatives separately at the same radius.

\begin{corollary}[Incompatibility of two estimates with a common radius]\label{cor:lamantin-one-radius}
Let $1<s<2$. Assume the hypotheses on the triples in Proposition~\ref{prop:lamantin-middle-jet} apart from~\eqref{eq:lamantin-middle-small}, with~\eqref{eq:three-log-speed} and~\eqref{eq:three-frozen-cutoff-range} at all three entrances. There is no sequence of positive radii $R_j$ satisfying both
\bse
\bel{eq:lamantin-radius-two}
 R_j|\ehat G_j|+R_j^2|\ehat^2G_j|\lesssim_L\ell_j^p ,
\ee
at these entrances for a fixed $p$, and
\bel{eq:lamantin-radius-sum}
 \sum_j K_j^{s-1}|u_j|/R_j<+\infty,\qquad K_j=\Kmax(l_j),
\ee
\ese
where one sums over distinct entrances. The same holds with any additional factor greater than or equal to one in this sum.
\end{corollary}

\begin{proof}
Even boundedness of the summands in~\eqref{eq:lamantin-radius-sum} gives
\begin{equation*}
 R_j^{-1}\lesssim_L d_j^{2/s-1}\ell_j^{p'}
\end{equation*}
by the lower bounds for the cutoff and speed. Since $2/s-1<1$, the first term in~\eqref{eq:lamantin-radius-two} yields~\eqref{eq:lamantin-middle-small} for some $\eta>0$. The second gives $|X^2G_i|=o(d_i^2)$ as $d_i\to\infty$ with $L$ fixed. This contradicts~\eqref{eq:lamantin-middle-jet}.
\end{proof}

On the histories of Theorem~\ref{thm:lamantin-two-alternatives}, almost every limiting direction gives infinitely many such triples of comparable times. Indeed the full intervals in Lemma~\ref{lem:lamantin-additive-speed} have arbitrarily many crossings of the two vertical sides and no visit to wall $3$. In the unfolded chart the sign of the horizontal velocity is fixed. At an entrance the derivative of the vertical wall form along the ray has magnitude comparable to $h/A$ by the calculation in~\eqref{eq:lamantin-speed-height}. Its sign is the incoming one since $h/A\gg d_i^{-2/3}$ there. Thus the ray enters each next strip through the side in the direction of its motion. The two sides of the folded strip alternate. The derivative hypotheses of Proposition~\ref{prop:lamantin-middle-jet} still have to be checked on those histories.

There is also a conclusion using only the first term in~\eqref{eq:lamantin-radius-two}. On histories as in Theorem~\ref{thm:lamantin-two-alternatives}, if both this first bound and~\eqref{eq:lamantin-radius-sum} hold at all late entrances at walls $1,2$, then $\sum_i |u_i E_iG_i|<+\infty$. Indeed any fixed power of $\ell_i$ is dominated eventually by $K_i^{s-1}$ in~\eqref{eq:three-frozen-cutoff-range}. By~\eqref{eq:lamantin-two-terms} the corrected product $2H_i-E_i\mathfrak h_i$ then converges. The large projections of both signs in~\eqref{eq:lamantin-large-projection} force both signs of $H_i$ almost everywhere. Under the uniform assumptions of Corollary~\ref{cor:lamantin-close-zero} on the transfers, its proof now gives $\liminf_i|H_i|\lesssim B_L^{-1}$ since $|u_i E_iG_i|\to0$.

\paragraph{Comparison with the estimates in Part~II.}
Lemma~\ref{lem:three-radius-division} integrates the scalar cost along the reference line at the radius $R_{\vS}=b_V^\theta$, $0<\theta<2/s-1$. Indeed the corresponding series~\eqref{eq:lamantin-radius-sum} also converges under the logarithmic count. At scale $2+l_i\asymp d_i^2$,~\eqref{eq:three-radius-speed} and~\eqref{eq:three-frozen-cutoff-range} give
\begin{equation*}
 K_i^{s-1}|u_i|/R_{\vS}(l_i)
   \lesssim d_i^{-(2/s-1-\theta)}(1+\log d_i)^p .
\end{equation*}
The obstruction in Corollary~\ref{cor:lamantin-one-radius} concerns the additional estimate~\eqref{eq:lamantin-radius-two} at that radius. In particular it leaves open the use of a smaller radius in~\eqref{eq:lamantin-relaxed-entry} and a signed difference before applying a norm. Likewise Proposition~\ref{prop:26-count-ratio} estimates the logarithmic derivatives through the last reached entrance while the original count holds. Its hypotheses on that count do not follow from the enlarged test~\eqref{eq:lamantin-relaxed}. Proposition~\ref{prop:three-scalar-sensitivity} shows why estimates on an arbitrary analytic profile prescribed at a late entrance would need additional information. Its example applies to the scalar recurrence. In the following argument we always vary data prepared at $t_0$ and use their actual incoming profiles.

\subsection{Small values of the individual coefficients at the end of a reflection}
\label{subsec:lamantin-individual}

We return to the variation of the observation time in~\eqref{eq:elephant-moving-entrance}. There are two advantages to observing the coefficient changed by a completed reflection. Its time derivative is already exponentially small at the exit. Moreover, a failure of the coefficient condition can be detected using past exits only. In particular we need neither the logarithm of a possibly vanishing outgoing coefficient nor a choice of sign for the product.

\paragraph{Variation of an entrance or an exit.}
Use the logarithmic ridge law, the switching heights~\eqref{eq:common-switching} and the standard wall rate of~\autoref{def:standard-rolling-triples}. We use $\ell_{\log}(t)=\log t$ in estimates and retain $e^{-\hstop(t)}=(1+\log(2+t))^{-1}$ in the definition of a small exit. Keep the center fixed. In a cell of the initial law of Proposition~\ref{prop:lamantin-direction}, let $\theta$ be a scalar coordinate, for instance the longitudinal coordinate. For a differentiable family of initial data put
\begin{equation*}
 J_L=\|\partial_\theta U(t_0)\|_{G^\infty_{s,R_0/2}},
\end{equation*}
including the inverse frame. We keep this factor in the estimates since changing the size of the initial interval can change $J_L$.

\begin{lemma}[Variation due to the displacement of an observation]\label{lem:lamantin-displacement}
Consider a regular branch of pointed developments on the doubled balls in dimension $3$, in the billiard-time gauge. Assume the strict ridge separation, free and single-wall estimates of Step~{\bf 1} of Proposition~\ref{prop:lamantin-concentration}, the polynomial bounds on the fields and their fixed spatial derivatives used there, and~\eqref{eq:three-uniform-variation} with $\delta<1/6$ through the observation. Let $\tau$ be an entrance or exit of Definition~\ref{def:billiard-decomposition} at the center, with its label fixed locally. At an exit use the completed reflection estimate and the duration bound obtained from Proposition~\ref{prop:single-wall-endpoints} and~\eqref{eq:three-log-speed}. Write $\widetilde\tau=2+\tau$. For $F=S/2,T/2,ST$ one has
\bse
\bel{eq:lamantin-time-variation}
 |\tau'(\theta)|\lesssim J_L\sqrt{\widetilde\tau}\,
       \ell_{\log}(\tau)^{3\beta/2}
       \exp\bigl(C\widetilde\tau^\delta\log\widetilde\tau\bigr),
\ee
\bel{eq:lamantin-cut-variation}
 \Bigl|\frac{d}{d\theta}F(\tau(\theta),x_*)
                  -(\partial_\theta F)(\tau(\theta),x_*)\Bigr|
       \leq C J_L e^{-c\widetilde\tau^{1/6}} .
\ee
\ese
With the logarithmic count the sum of the errors in~\eqref{eq:lamantin-cut-variation} over all observations with $2+\tau\geq B$ is at most $C'J_L e^{-c'B^{1/6}}$.
\end{lemma}

\begin{proof}
\noindent{\bf 1.} \emph{The normal speed relative to the switching height.}
At the center write $z_A=w_A\cdot\va$. Let $\lambda=1/3$ at entry and $\lambda=2/3$ at exit. At entry the normal speed is negative and satisfies~\eqref{eq:three-log-speed}. At exit it is positive with the same modulus up to a rapidly decreasing error, and the entrance and exit times are comparable after adding two. Since $\dot\hsub(\tau)=O(\widetilde\tau^{-5/6})$, in either case we have
\begin{equation*}
 |w_A\cdot\vb(\tau)-\lambda\dot\hsub(\tau)|
      \gtrsim\widetilde\tau^{-1/2}\ell_{\log}(\tau)^{-3\beta/2}.
\end{equation*}
The implicit function theorem applied to $z_A(\tau)=\lambda\hsub(\tau)$ gives
\bel{eq:lamantin-time-rule}
 \tau'(\theta)=-\frac{\partial_\theta z_A(\tau)}
                  {w_A\cdot\vb(\tau)-\lambda\dot\hsub(\tau)} .
\ee
The numerator is a variation at fixed time. By linearity, Proposition~\ref{prop:three-uniform-variation} bounds it by $C J_L\exp(C\widetilde\tau^\delta\log\widetilde\tau)$, proving~\eqref{eq:lamantin-time-variation}. An observation prescribed at the fixed initial time has zero displacement.

\vskip.2cm
\noindent{\bf 2.} \emph{The fields at the switching height.}
At this time the active height is at least $\hsub/3$ and the other heights have the ridge separation. In the equations for shear and torsion each wall term therefore carries an exponential factor bounded by $e^{-c_0\widetilde\tau^{1/6}}$. The same bound with a smaller $c_0$ holds after taking the spatial derivatives in these equations, since the remaining factors cost at most a polynomial. The discarded terms have the same decay by the free estimates of Step~{\bf 3} of Proposition~\ref{prop:lamantin-concentration}. Thus $|\partial_t F(\tau)|\lesssim e^{-c_1\widetilde\tau^{1/6}}$, also for the product by the ordinary product rule. Multiplication by~\eqref{eq:lamantin-time-variation} proves~\eqref{eq:lamantin-cut-variation} since $\delta<1/6$. On a dyadic time interval the number of observations costs at most a power of its logarithm. Summing from the interval containing $B$ gives the last bound.
\end{proof}

\paragraph{The last passage which changed a given coefficient.}
For each completed passage at wall $1$ or $2$ with exit $r_i$ define
\bel{eq:lamantin-outgoing}
 Z_i^+=
 \begin{cases}
 S(r_i,x_*)/2,& A_i=1,\\
 T(r_i,x_*)/2,& A_i=2 .
 \end{cases}
\ee
These are the coefficients of the opposite walls. At a passage at wall $3$ the change of $S$ in~\eqref{eq:three-transfer-table} will be included in the error. We use the gap~\eqref{eq:elephant-gap} at the center, with $\vartheta=4/5$.

\begin{lemma}[Detection of a first contact by an earlier exit]\label{lem:lamantin-last-update}
Start in a Kasner epoch with all three moduli at least $c_0>0$ independently of $L$. Up to a finite observation, assume the ridge and compression estimates in Step~{\bf 1} of Proposition~\ref{prop:lamantin-concentration}, the logarithmic count, the free bounds~\eqref{eq:three-zero-target}, the single-wall transfers and the hypotheses of Proposition~\ref{prop:wall-variation-before-stop} up to first contact. In particular on an unfinished passage assume the protected component estimate for the active wall. For all sufficiently large $L$, at the first zero of the central gap~\eqref{eq:elephant-gap} one has at least one completed exit at or before that time with
\bel{eq:lamantin-small-exit}
 |Z_i^+|\leq 4e^{-\hstop(r_i)}.
\ee
At the first zero only the estimates through that time are required.
\end{lemma}

\begin{proof}
\noindent{\bf 1.} \emph{Changes after an update.}
As long as the gap is positive the active coefficient has the required lower bound during each passage. Indeed another low wall is excluded there by the ridge inequality. This remains true up to contact by continuity. Proposition~\ref{prop:wall-variation-before-stop} therefore gives $|C_3|\geq c_0/2$. Suppose no exit satisfies~\eqref{eq:lamantin-small-exit}. Fix a free time $v$ through contact. For $S/2$ take the last completed exit at wall $1$ up to $v$, and for $T/2$ take the last completed exit at wall $2$. Use $t_0$ when the corresponding list is empty. Denote the selected time for the coefficient under consideration by $r$.

On $[r,v]$ the free flights and the passages protecting this coefficient contribute only rapidly decreasing errors. At wall $3$ only $S/2$ changes to leading order, by $-I W/2$ with $W=\vS_1{}^3$. Since $|C_3|\geq c_0/2$, its cost is at most $C(2+l_i)^{-1/2}\ell_i^p$ by the normal speed and free bounds. The logarithmic count and the rapid errors give a total after $r$ bounded by
\bel{eq:lamantin-update-tail}
 C(2+r)^{-1/2}\ell_{\log}(r)^{p'}\leq e^{-\hstop(r)}
\ee
for $L$ large. This estimate uses no information about the next update. At time $r$ the modulus exceeds $4e^{-\hstop(r)}$, also if $r=t_0$. Consequently the modulus at $v$ exceeds $3e^{-\hstop(v)}$, by monotonicity. The argument applies separately to the two coefficients.

\vskip.2cm
\noindent{\bf 2.} \emph{The last, possibly incomplete, passage.}
At free times the first alternative in the maximum in~\eqref{eq:elephant-gap} is now strictly positive. During a passage the active coefficient has modulus at least $2e^{-\hstop(t)}$ by its entrance bound and the protected component estimate, including at the last observation. Moreover $z_A\leq 2\hsub/3\leq 2\fsub(\vatot)/3$ by the switching rule and compression. The term of the maximum corresponding to this wall is therefore at least $\min(3e^{-\hstop(t)}/5,2\fsub(\vatot)/15)>0$. A first zero is impossible in either case.
\end{proof}
\paragraph{A sufficient estimate on a single shear component.}
For the detection of an earlier exit in~\autoref{lem:lamantin-last-update}, one can dispense with~\eqref{eq:three-zero-target} and the appeal to~\autoref{prop:wall-variation-before-stop} as follows. Keep the initial margins, the active wall bound up to contact and the free and single-wall transfers with rapidly decreasing errors on the observed portions. Assume the estimates used in~\eqref{eq:three-weighted-W} and that its right-hand side is $o_L(1)$, as follows in particular from~\eqref{eq:three-weighted-first-only} with bounded frame coefficients.

At wall $2$ the change in $2C_3$ is $I_i(v_i)W_i$ up to the error in~\eqref{eq:three-transfer-table}. The active wall bound gives $|I_i(v_i)|\lesssim\ell_i U_i$ up to rapidly decreasing errors by~\eqref{eq:upper-primitive} and the normal velocity estimate in Step~{\bf 2} of~\autoref{prop:three-signed-increments}. At the other walls $C_3$ is protected. Thus $|C_3|\geq c_0/2$ throughout for large $L$. At wall $3$ it follows that $|I_i(v_i)|\lesssim U_i$ up to the same errors. For every $r$ in Step~{\bf 1}, multiply the changes of $S/2$ at wall $3$ after $r$ by $\ell_{\log}(r)$. Since $\ell_{\log}(r)\leq\ell_i$ for $l_i\geq r$, their total absolute value after multiplication is bounded by $C\sum_{l_i\leq v}\ell_i U_i|W_i|+o_L(1)=o_L(1)$. Here completed direct passages and the free errors are summable even with the logarithmic weight. Since $e^{\hstop(r)}\asymp\log r$, this gives the bound $e^{-\hstop(r)}$ needed in place of~\eqref{eq:lamantin-update-tail}. Step~{\bf 2} is unchanged. There is a shorter alternative. Corollary~\ref{cor:last-shear-update} uses the signed sum~\eqref{eq:three-pair-shear} to protect $C_3$. It then estimates the change of $S$ starting at its last update at wall $1$, using~\eqref{eq:last-shear-after}. It suffices to control the signed sum in~\eqref{eq:last-shear-trace} at those exits. This argument concerns detection only. When using the first variation at a moving exit, we still need~\autoref{lem:lamantin-displacement}.

\paragraph{Probability under the original joint law.}
We give a version of Lemma~\ref{lem:elephant-slice-mass} which allows branches of arbitrarily small width. We will count preimages at a given value of the coefficient. In particular branches which have already been excluded do not have to be extended up to the end of the time interval.

Use the initial disintegration of Proposition~\ref{prop:elephant-joint-law} in its parameter cells. Write $f_L(\theta,\xi)\,d\theta\,d\nu_L(\xi)$ for the joint law, including the center, the mixture weights, the cell indices and the remaining random variables in this notation. We can take $\theta$ to be a seed parameter on a rectangle, or use the longitudinal coordinate after including the Jacobian. A representative of the density is fixed throughout. No restriction to a surviving set is renormalized.

Select the first completed exit satisfying~\eqref{eq:lamantin-small-exit} up to the central, ridge or count stop, including a tie. Use no observation on a history with no such exit. For each $\xi$, use countably many open intervals on which the corresponding exit time and coefficient are $C^1$ functions of $\theta$. Only a measurable subset of an interval may be selected. Assign an observation covered several times to the first of its intervals. These conventions apply also when the first contact is at an endpoint, by using a local regular extension of that particular passage. We require measurable charts for these observations up to a set of joint measure zero. They follow, for instance, from local $C^1$ dependence through the regular trace and the simple crossings in~\eqref{eq:lamantin-time-rule}, by a countable covering in the separable data space. Local extension does not impose any surviving condition on neighboring data.

On an assigned subset let $Z(\theta,\xi)=Z_i^+$ and let $V(\theta,\xi)$ be the variation of that same coefficient at the \emph{fixed} time $r_i$, evaluated before varying the exit. In the interval $2^j\leq 2+r_i<2^{j+1}$ let $p_j$ be the joint probability of a selected exit with
\bel{eq:lamantin-flat}
 |V|\leq 2C J_L e^{-c2^{j/6}},
\ee
where $C,c$ are the constants of~\eqref{eq:lamantin-cut-variation}. Denote by $D_j(z)$ the following integral over the remaining selected exits in this interval,
\bel{eq:lamantin-multiplicity}
 D_j(z)=\int\sum_{\substack{\text{assigned branches and }\theta\\
                          Z(\theta,\xi)=z,\ \text{\eqref{eq:lamantin-flat} fails}}}
              \frac{f_L(\theta,\xi)}{|V(\theta,\xi)|}\,d\nu_L(\xi).
\ee
In the sum the interval index is fixed to be $j$. Thus the number of branches, their domains, and the initial masses all enter the estimate.

\begin{proposition}[Mass of first contacts with the coefficient condition]\label{prop:lamantin-level-mass}
Under the hypotheses of Lemmas~\ref{lem:lamantin-displacement} and~\ref{lem:lamantin-last-update}, use the disintegration and the regular observations just specified. Let $j_0$ be a lower bound for the dyadic indices of all exits, chosen with $2^{j_0}\asymp L^2$. The probability of a first contact with the central gap before or at the other stops is at most
\bel{eq:lamantin-level-mass}
 \mathcal P_L=\sum_{j\geq j_0}p_j+
      2\sum_{j\geq j_0}\int_{-b_j}^{b_j}D_j(z)\,dz,
 \qquad b_j=\frac{4}{1+j\log 2}.
\ee
In particular $\mathcal P_L=o_L(1)$ as $L\to\infty$ if $\sum_{j\geq j_0}p_j=o_L(1)$ and, for some $\epsilon_1>0$ independently of $L$, one has
\bel{eq:lamantin-level-test}
 \operatorname*{ess\,sup}_{|z|\leq b_j}D_j(z)
               \lesssim (1+j)^{-\epsilon_1}\qquad(j\geq j_0).
\ee
\end{proposition}

\begin{proof}
Lemma~\ref{lem:lamantin-last-update} provides an exit on every history under consideration. The index of the first small exit may be much earlier than the index of contact. The sets counted by $p_j$ are disjoint. Off these sets,~\eqref{eq:lamantin-cut-variation} gives $|\partial_\theta Z|\geq |V|/2>0$. On each branch the open set where $\partial_\theta Z\ne0$ is a countable union of intervals of strict monotonicity. On each interval change variables from $\theta$ to $z=Z(\theta,\xi)$ with the indicator of the assigned subset in the integrand. The integrand after this change is $f_L/|\partial_\theta Z|$ at the inverse point, bounded by $2 f_L/|V|$. Only $|z|\leq b_j$ occurs. Summing and integrating in $\xi$ by Tonelli's theorem proves~\eqref{eq:lamantin-level-mass}. The change of variables also shows that null sets in the definition of the density do not affect the integral. Under~\eqref{eq:lamantin-level-test} the second sum costs at most $C(1+j_0)^{-\epsilon_1}$.
\end{proof}

A uniform bound on $D_j$ alone would give a harmonic series in this estimate. The pointwise test~\eqref{eq:lamantin-level-test} can be replaced by smallness of the sum of the integrals in~\eqref{eq:lamantin-level-mass}. This distinction matters if only a small fraction of the branches reaches a given level.

\paragraph{Continuation with a separate stop for the coefficients.}
We now combine the three tests. We test the coefficient margin during the evolution. The estimates on comparison paths will only be needed as long as a weaker margin is satisfied.

\begin{theorem}[Selection with a test on the outgoing coefficients]\label{thm:lamantin-three-stops}
Let $n=3$, $1<s_{\rm seed}<s<2$ and $\beta>2$. Take the prepared initial law~\eqref{eq:lamantin-preparation} of Proposition~\ref{prop:lamantin-direction}, the same compact set of centers, doubled balls, billiard-time gauge and logarithmic rates as in Theorem~\ref{thm:lamantin-growing}. Denote the central gap in~\eqref{eq:elephant-gap} by $g_\vartheta$. For a fixed sufficiently small $\epsilon>0$, stop at the first equality in the first line below. The second line gives the conditions on comparison paths. We impose
\bel{eq:lamantin-three-stops}
 \begin{aligned}
 m(\va)&\geq 2\fsub(\vatot),&
 \mathcal N_{1/2}&\leq\epsilon,& g_{4/5}&\geq0,\\
 m(\va)&\geq 3\fsub(\vatot)/2,&
 \mathcal N_{1/2}&\leq2\epsilon,& g_{9/10}&\geq0 .
 \end{aligned}
\ee
Assume the following properties.
\begin{enumerate}
\item On every finite interval subject to the weaker tests and the bootstrap bounds, assume the free and single-wall hypotheses of Corollary~\ref{cor:lamantin-reduction}, the assumptions of Proposition~\ref{prop:three-first-only} on the data, rates and bootstrap bounds with $\Xi_{\vS}=\deltab\hder$, and the weighted estimate~\eqref{eq:three-weighted-first-only} for the incoming derivatives. Either sufficient bound in Corollary~\ref{cor:lamantin-reduction} may be used. Assume the nonlinear improvements, finite endpoint criterion and fixed-time variations in the second hypothesis of that corollary up to these tests. No persistence of $g_{9/10}\geq0$ beyond its first zero is assumed.
\item Assume the transfer bounds, protection of wall $3$, regularity of the observations and disintegration of Proposition~\ref{prop:lamantin-level-mass} through the first stop. Use the quantity $\mathcal P_L$ in~\eqref{eq:lamantin-level-mass} for this same law.
\end{enumerate}
For sufficiently large $L$, one has
\bel{eq:lamantin-three-cost}
 \mathbb P(\text{a finite first contact})\leq
 C_{\epsilon,\beta}\bigl((\log L)^{1-\beta/2}+(1+\log B_L)^{-1/2}\bigr)
   +\mathcal P_L .
\ee
If the right-hand side is less than $1-\alpha$ for $0<\alpha<1$, one obtains a single original conditioned Gaussian law with positive probability of an infinite pointed rolling development on a set of centers of normalized volume greater than $\alpha$. Under the geometric hypotheses of Theorem~\ref{thm:elephant-observers} one also obtains its conclusion for timelike observers.
\end{theorem}

\begin{proof}
\noindent{\bf 1.} \emph{The additional margin on the comparison paths.}
Up to either level the strict spatial margins for the rolling alternative follow from the corresponding central gap. Indeed the spatial oscillation on the doubled ball is exponentially small, and replacing $\vartheta$ by any fixed larger number below one gives a margin at least $c/\ell_{\log}(t)$ by the calculation following~\eqref{eq:elephant-gap}. For the weaker paths one can take $19/20$ on the balls. Thus a change of active wall does not require the other coefficients to be bounded below during a passage. On these intervals~\eqref{eq:three-weighted-first-only} gives both tests in~\eqref{eq:three-profile-budgets}, and the assumed improvements and continuation give regularity through every finite first contact.

\vskip.2cm
\noindent{\bf 2.} \emph{The angular estimate.}
When $g_{4/5}\geq0$ the gap $g_{9/10}$ is at least $c/\ell_{\log}(t)$. At interpolated radii in $[D,2D]$ its Lipschitz bound is $C D^p\exp(C D^{2\delta}\log D)$ by the calculation after~\eqref{eq:elephant-gap}. The other two gaps have the bounds in Step~{\bf 2} of Corollary~\ref{cor:lamantin-reduction}. The increments of the direction are estimated on precisely these weaker paths as in Step~{\bf 3} of Proposition~\ref{prop:lamantin-concentration}. Thus Lemma~\ref{lem:elephant-buffer} applies with $2\delta<b<1/3$. It gives the same comparison and hence the arc bound~\eqref{eq:lamantin-arc} through the first of the three contacts. The small exits used for the probability calculation are not additional branch restrictions in this comparison.

\vskip.2cm
\noindent{\bf 3.} \emph{The initial measure of the three events.}
Apply Proposition~\ref{prop:lamantin-relaxed} with $\gamma=1/2$ and the coefficient gap as auxiliary stop. The probability of reaching the ridge or count level first is bounded by the first term of~\eqref{eq:lamantin-three-cost}. Proposition~\ref{prop:lamantin-level-mass} bounds the remaining event by $\mathcal P_L$. Ties are harmless for this upper bound. Theorems~\ref{thm:elephant-centers} and~\ref{thm:elephant-observers} apply with the resulting total loss. All three tests use the same data and the same center at every finite time.
\end{proof}

\subsection{The weighted sum of incoming derivatives on the reached intervals}
\label{subsec:lamantin-height-sum}

\paragraph{Keeping the actual height of the trajectory.}
In~\eqref{eq:three-entrance-dyadic} the square of the height of the trajectory is bounded by the largest value allowed by ridge separation. We now keep this square in the sum and estimate its distribution. We use a continuous test to impose the resulting bound also on the comparison paths. The test only involves the position and the radial variable.

Fix a Lipschitz function $\chi$ with values in $[0,1]$, supported in $[1/2,4]$ and equal to one on $[1,2]$. For $2^j\leq 2+t<2^{j+1}$ we use the enlarged interval in defining a maximum. More precisely, for every $j$ and every reached time $t$ write
\bel{eq:lamantin-height-max}
 M_j(t)=\max_{t_0\leq v\leq t}
     \chi\bigl(2^{-j}(2+v)\bigr)\frac{\vatot(v,x_*)}{\rho(v,x_*)},
 \qquad j_0=\lfloor\log_2(2+t_0)\rfloor .
\ee
The cutoff vanishes before the enlarged interval is reached. All the sums below begin at $j_0$.

\begin{lemma}[A bound using the height at the observed times]\label{lem:lamantin-height-weight}
Under the hypotheses of the dyadic estimate~\eqref{eq:three-entrance-dyadic} in dimension $3$, at every reached time $t$ one has
\bel{eq:lamantin-height-weight}
 \sum_{l_i\leq t}\ell_i^2\mathfrak b_i U_i\Lambda_{i,1}
 \lesssim \sum_{j\geq j_0}
          (1+j)^2 M_j(t)^2\,2^{-j}
            \max_{i\in\mathcal J_{2^j}}\Lambda_{i,1}.
\ee
The lists on the right are taken up to $t$, with zero for an empty list. Suppose the phase comparison~\eqref{eq:lamantin-common-phase} and the angular estimate~\eqref{eq:lamantin-arc} hold on the reached radial intervals up to a possibly earlier stop. Write $M_j^*$ for the supremum of $M_j(t)$ up to that stop. For any deterministic $\varpi_j\geq0$ and $b>0$, one has
\bel{eq:lamantin-height-tail}
 \mathbb P\Bigl(\sum_{j\geq j_0}\varpi_j(M_j^*)^2\geq b\Bigr)
     \lesssim b^{-1/2}\sum_{j\geq j_0}\sqrt{\varpi_j}.
\ee
\end{lemma}

\begin{proof}
\noindent{\bf 1.} \emph{The normal velocities.}
At each entrance in the list, $\mathfrak b_i\lesssim\vbtot(l_i)$ and $\rho^2\vbtot\lesssim Y\vatot$ with $Y\asymp1$. Thus $\mathfrak b_i\lesssim 2^{-j/2}M_j(t)$. By Step~{\bf 1} of Lemma~\ref{lem:three-speed-tail} the sum of the $U_i$ on this list is bounded by a constant times $\mathfrak b_i$ at its first entrance. At an unfinished last passage only $U_i\lesssim\mathfrak b_i$ is used. Combining these estimates gives~\eqref{eq:lamantin-height-weight}.

\vskip.2cm
\noindent{\bf 2.} \emph{The square of the height.}
Since $\rho^2\asymp 2+t$, the enlarged time interval meets at most a fixed number of dyadic radial intervals. On each, the comparison ray is followed for a parameter in a fixed bounded interval about $\log(D/L)$, with $D$ the radial scale. Its folded height is within a fixed factor of the actual height by~\eqref{eq:lamantin-common-phase} and the Lipschitz bound on the logarithm of the height. By the angular occupation estimate~\eqref{eq:cone-occupation}, the cusp volume~\eqref{eq:chamber-cusp-volume} and~\eqref{eq:lamantin-arc}, we obtain
\begin{equation*}
 \mathbb P(M_j^*>u)\leq C\min(1,u^{-1})\qquad(u>0).
\end{equation*}
Only the comparison ray needs to be extended to the end of the parameter interval. For $\varpi_j>0$, integration of this tail gives
\begin{equation*}
 \mathbb E\min\bigl(1,\varpi_j(M_j^*)^2/b\bigr)
 \leq\int_0^1\min\bigl(1,C\sqrt{\varpi_j/(b x)}\bigr)\,dx
 \leq 2C\sqrt{\varpi_j/b}.
\end{equation*}
On the event in~\eqref{eq:lamantin-height-tail} the sum of these truncated variables is at least one. Summation gives the estimate without an independence assumption.
\end{proof}

\paragraph{A sufficient growth rate independent of the ridge exponent.}
For $\varepsilon>0$ put
\bel{eq:lamantin-height-weight-choice}
 \varpi_j=\frac{1}{(1+j)^2(1+\log(1+j))^{2+2\varepsilon}},
 \qquad b_L=\Bigl(\sum_{j\geq j_0}\sqrt{\varpi_j}\Bigr)^{2/3},
 \qquad \mathcal H(t)=\sum_{j\geq j_0} \varpi_j M_j(t)^2 .
\ee
The exponent $2/3$ balances the size of the permitted sum and the estimate for the discarded probability. In particular $b_L\asymp(1+\log(1+j_0))^{-2\varepsilon/3}$.

\begin{proposition}[A weaker sufficient estimate on the incoming derivatives]\label{prop:lamantin-height-test}
In the setting of Theorem~\ref{thm:lamantin-three-stops}, with any fixed $\beta>2$, impose also $\mathcal H\leq b_L$ on the tested histories and $\mathcal H\leq 2b_L$ on the comparison paths. Through the weaker tests replace the hypothesis~\eqref{eq:three-weighted-first-only} by the incoming bound
\bel{eq:lamantin-log-entry}
 \Lambda_{i,1}\lesssim
 \frac{\widetilde t_i}{\ell_i^4(1+\log\ell_i)^{2+2\varepsilon}}
\ee
and the hypotheses on velocities used for~\eqref{eq:three-entrance-dyadic}. Keep the other assumptions of the theorem up to the respective levels. Then the probability estimate~\eqref{eq:lamantin-three-cost} holds with the additional term $C_\varepsilon b_L$, using only the exits reached before or at the new stop. The same selection conclusion holds when the resulting upper bound is less than $1-\alpha$.
\end{proposition}

\begin{proof}
\noindent{\bf 1.} \emph{Deterministic continuation before estimating probabilities.}
By~\eqref{eq:lamantin-height-weight} and~\eqref{eq:lamantin-log-entry} the weighted sum is bounded by $C\mathcal H(t)\leq2Cb_L=o_L(1)$ on every weaker interval. This gives both estimates in~\eqref{eq:three-profile-budgets}. In particular~\eqref{eq:three-weighted-W} controls the accumulated changes involving $\vS_1{}^3$ in the detection of a first small exit. These implications hold before we use any bound on the probability of reaching the new level.

\vskip.2cm
\noindent{\bf 2.} \emph{Comparison across the stopped set.}
The new test is continuous and nondecreasing. To compare two paths at equal interpolated radii, take the maximum in~\eqref{eq:lamantin-height-max} over the same preceding interval of the interpolation variable on both paths. The bound for the derivative of the hitting time after~\eqref{eq:elephant-gap} and the Lipschitz bound on $\chi$ give a common Lipschitz bound $CD^p\exp(CD^{2\delta}\log D)$ at scale $D$. Taking a maximum preserves this bound. Squaring and summing the $O(\log D)$ nonzero terms changes only the polynomial. On the stronger histories the margin to the weaker level is at least $b_L$, bounded below by an inverse power of $D$ since $D\gtrsim L$. Initially only a bounded number of neighboring indices contribute. Since the normalized initial positions stay in a compact set, we have $\mathcal H(t_0)=O(\varpi_{j_0})<b_L$ by~\eqref{eq:lamantin-height-weight-choice}. Thus the comparison in Lemma~\ref{lem:elephant-buffer} gives~\eqref{eq:lamantin-arc} through the additional stop.

\vskip.2cm
\noindent{\bf 3.} \emph{The cost of this stop.}
Lemma~\ref{lem:lamantin-height-weight} now applies to the stopped histories. The probability of a first contact with $\mathcal H=b_L$ is bounded by $C b_L^{-1/2}\sum_j\sqrt{\varpi_j}=C b_L$. The preceding three estimates of Theorem~\ref{thm:lamantin-three-stops} apply with this auxiliary stop. Adding the probabilities and using the same selection argument proves the result.
\end{proof}

\paragraph{Different estimates for the three walls.}
The term $\ell_i^2\mathfrak b_i U_i$ in~\eqref{eq:lamantin-height-weight} accounts for a derivative at a first passage followed by multiplication by a later wall integral. By Proposition~\ref{prop:three-pairs} the only ordered pairs involved in the estimates for the bounded components are $(1,2)$, $(2,3)$ and $(3,2)$. Only the first pair can occur repeatedly high in the cusp. We exploit this distinction both for continuation and for the detection of a first small exit.

\begin{proposition}[A directional estimate at the center and a bound on the full Gevrey norm]\label{prop:lamantin-pair-test}
Take the stopped developments of Proposition~\ref{prop:lamantin-height-test} with $\beta>2$ and $\Xi_{\vS}=\deltab\hder$. Assume the transfer estimates and the bootstrap bounds of Proposition~\ref{prop:three-pairs}. In place of~\eqref{eq:lamantin-log-entry} one may use the following estimates up to the weaker tests. At completed reflections one assumes the following bounds on derivatives taken at fixed time
\bse
\bel{eq:lamantin-pair-direction}
 \begin{aligned}
 \bigl|[\ve_2(l_i)\log|C_i|](x_*)\bigr|
 &\lesssim\frac{\widetilde t_i}{\ell_i^4(1+\log\ell_i)^{2+2\varepsilon}}
 &&(A_i=1),\\
 \bigl|[\ve_1(l_i)\log|C_i|](x_*)\bigr|
 &\lesssim\frac{\widetilde t_i}{\ell_i^2(1+\log\ell_i)^{1+\varepsilon}}
 &&(A_i=2,3).
 \end{aligned}
\ee
At all entrances, including the last one, one assumes that the full norm in~\eqref{eq:three-entry-log-first} satisfies
\bel{eq:lamantin-pair-gevrey}
 \Lambda_{i,1}\lesssim
 \frac{\sqrt{\widetilde t_i}\,\deltab\hder(l_i)}
      {\ell_i^2(1+\log\ell_i)^{1+\varepsilon}} .
\ee
\ese
Then the two sums in~\eqref{eq:three-pair-shear} and~\eqref{eq:three-pair-torsion} are $o_L(1)$ in absolute value, as is the second quantity in~\eqref{eq:three-profile-budgets}. Moreover one has
\bel{eq:lamantin-pair-W}
 \sum_{l_i\leq t}\ell_i U_i|\vS_1{}^3(l_i,x_*)|=o_L(1).
\ee
Consequently one has the same probability estimate as in Proposition~\ref{prop:lamantin-height-test}, under its other hypotheses. With $\deltab$ fixed the numerator in~\eqref{eq:lamantin-pair-gevrey} is comparable to $\widetilde t_i^{4/3}$.
\end{proposition}

At a completed reflection the operator in~\eqref{eq:spatial-impulse-operator} contains $\ve_2(l_i)$ at wall $1$ and $\ve_1(l_i)$ at walls $2$ and $3$. When the full free bounds~\eqref{eq:three-zero-target} are already available at both endpoints and the hypotheses of the projected derivative estimate~\eqref{eq:three-completed-direction} hold, that estimate gives~\eqref{eq:lamantin-pair-direction}. Indeed, for each fixed $M$ we have
\begin{equation*}
 \sqrt{\widetilde t_i}\,\ell_i^M
 =o\Bigl(\frac{\widetilde t_i}{\ell_i^4(1+\log\ell_i)^{2+2\varepsilon}}\Bigr)
 \qquad(l_i\to+\infty).
\end{equation*}
We keep~\eqref{eq:lamantin-pair-direction} explicit since the continuation argument allows larger amplitudes at free times. At an unfinished last passage we use only the entrance estimate~\eqref{eq:lamantin-pair-gevrey} for these derivatives.

\begin{proof}
\noindent{\bf 1.} \emph{The two derivatives used in the pairs.}
Write $Z_i=\vatot(l_i,x_*)$ in this proof. Throughout a nonempty interval of index $j$, the $Z_i$ are comparable, by integration of $\vbtot\lesssim\vatot/(2+t)$. If $Z$ is the value at its first entrance, the velocity estimate and the count in Step~{\bf 1} of Proposition~\ref{prop:three-count-growth} give
\bel{eq:lamantin-pair-count}
 \sum_{i\in\mathcal J_{2^j}}U_i\lesssim Z/2^j,\qquad
 \#\mathcal J_{2^j}\lesssim 1+Z/2^{j/2}\lesssim 1+M_j(t).
\ee
Indeed we telescope from the first entrance as in Lemma~\ref{lem:lamantin-height-weight}. The count uses $|u_i|\lesssim 2^{-j/2}$ at that entrance. If the interval contains wall $3$, then $Z\lesssim 2^{j/2}$ by the same geometric argument. These bounds require no angular probability estimate. The polynomial bounds through two spatial derivatives, $|C_i|\gtrsim\ell_i^{-1}$ and the exponentially small spatial radius~\eqref{eq:elephant-radius} extend~\eqref{eq:lamantin-pair-direction} to the entrance ball with a rapidly decreasing additive error. We may thus use it on all subsequent balls.

\vskip.2cm
\noindent{\bf 2.} \emph{Wall $1$ and the protection of wall $3$.}
Put $W_i=\vS_1{}^3(l_i,x_*)$. By the transfer table~\eqref{eq:three-transfer-table} only wall $1$ contributes a derivative to $W_i$. At that wall
$\ve_2 f_k=-(\ve_2 u_k)/C_k-f_k\ve_2\log|C_k|$, with $f_k=-u_k/C_k$ and the field evaluated at $l_k$. Since $|\ve_2 u_k|\lesssim1$, the table gives
\bse
\bel{eq:lamantin-pair-W-in}
 |W_i|\lesssim \qnum(l_i)\ell_i
 +\sum_{k<i}\ell_k U_k(1+\Xi_{\vS}(l_k))
 +\sum_{\substack{k<i\\A_k=1}}\ell_k U_k
                   \bigl|[\ve_2(l_k)\log|C_k|](x_*)\bigr| .
\ee
For the algebraic term we use only the bootstrap bound on the amplitude. We multiply by $\ell_i U_i$ and sum in $i$. The first two terms are summable with total $o_L(1)$ by the logarithmic count. For each completed $k$, the remaining weight satisfies $\sum_{i>k}\ell_i U_i\lesssim\ell_k\mathfrak b_k$ by Step~{\bf 1} of Lemma~\ref{lem:three-speed-tail}. The algebraic term therefore costs at most
\be
 C\sum_k\ell_k^2\mathfrak b_k U_k(1+\Xi_{\vS}(l_k))=o_L(1),
\ee
since $\mathfrak b_k U_k\lesssim\widetilde t_k^{-1}\ell_k^\beta$ and $\Xi_{\vS}(l_k)\lesssim\widetilde t_k^{5/6}$ by the logarithmic rates with $\beta>2$. For the last term we apply the deterministic summation~\eqref{eq:lamantin-height-weight} with the modulus of the directional derivative in place of $\Lambda_{k,1}$ and zero at the other walls. Its cost is at most
\be
 C\sum_{j\geq j_0}\varpi_j M_j(t)^2\leq 2C b_L .
\ee
\ese
This proves~\eqref{eq:lamantin-pair-W}. The same bound on the last term estimates the pair $(1,2)$ in~\eqref{eq:three-pair-shear}, since $|I_i(v_i)|\lesssim\ell_i U_i$ up to rapidly decreasing errors, also on an unfinished passage. In particular $C_3$ stays bounded away from zero by its initial margin and the transfer at wall $2$. We can now use $|f_i|\lesssim U_i$ and $|I_i(v_i)|\lesssim U_i$ up to the same errors at wall $3$.

\vskip.2cm
\noindent{\bf 3.} \emph{A pair containing wall $3$.}
For a completed wall $2$ at $l_k$, every later visit $i$ to wall $3$ has
$\sqrt{\widetilde t_i}\gtrsim Z_i\geq Z_k$ by Step~{\bf 1} and monotonicity of the total position. There are boundedly many such visits per doubled time interval. Summing $U_i\lesssim\widetilde t_i^{-1/2}$ on these intervals gives
\bel{eq:lamantin-third-tail}
 \sum_{\substack{i>k,\ l_i\leq t\\A_i=3}}|I_i(v_i)|\lesssim Z_k^{-1}.
\ee
The rapidly decreasing errors obey this estimate as well. This is the gain from the time needed to return from the cusp. For the pair $(2,3)$, summing first over $i$ and then over the earlier $k$ of index $j$ costs at most
\begin{equation*}
 C\sum_{\substack{k\in\mathcal J_{2^j}\\A_k=2}}
       \frac{\ell_k U_k}{Z_k}\,
          \|\ve_1(l_k)\log|C_k|\|_\infty
 \lesssim \frac{1}{(1+j)(1+\log(1+j))^{1+\varepsilon}}
\end{equation*}
by~\eqref{eq:lamantin-pair-count} and~\eqref{eq:lamantin-pair-direction}. For $(3,2)$ use $|f_k|\lesssim U_k$ and the bound $C\ell_k\mathfrak b_k$ for the later wall integrals by Lemma~\ref{lem:three-speed-tail}. Now $\mathfrak b_k\lesssim 2^{-j/2}$ and $\sum_{k\in\mathcal J_{2^j}}U_k\lesssim 2^{-j/2}$ whenever wall $3$ occurs. This gives the same summable bound. Its tail tends to zero as $j_0\to\infty$.

\vskip.2cm
\noindent{\bf 4.} \emph{The full norm at all entrances.}
For a nonempty interval take its first entrance $i_D$ with $D=2^j$. The second test of~\eqref{eq:three-profile-budgets} has the equivalent dyadic form~\eqref{eq:three-profile-dyadic} with $\Lambda_{i,1}$ in the sum. By~\eqref{eq:lamantin-pair-count}, the corresponding expression is bounded by
\begin{equation*}
 \frac{\log D}{\sqrt D\,\deltab\hder(l_{i_D})}
        \sum_{i\in\mathcal J_D}\Lambda_{i,1}
 \lesssim \frac{1+M_j(t)}{(1+j)(1+\log(1+j))^{1+\varepsilon}}
 \leq C\bigl(\sqrt{\varpi_{j_0}}+\sqrt{2b_L}\bigr).
\end{equation*}
Here we used $\hder(l_i)\asymp D^{5/6}$ on the interval, by~\eqref{eq:inverse-radius-factor} and the logarithmic count. The bound is uniform up to the last observed entrance. Proposition~\ref{prop:three-pairs} now applies in the nonlinear argument. For detection of a first small exit use~\eqref{eq:lamantin-pair-W} as in the argument following Lemma~\ref{lem:lamantin-last-update}. The comparison paths and the cost of the height test are treated as in Steps~{\bf 2} and~{\bf 3} of Proposition~\ref{prop:lamantin-height-test}.
\end{proof}

\paragraph{Continuation and variation on the comparison paths.}
We specify which estimates of Part~II suffice to carry out the comparison with the enlarged count. For the variation of the direction it suffices to bound a fixed number of derivatives of the linearized solution, since each corresponding error in the angular velocity is exponentially small. This observation does not give a comparably small error in the variation of an outgoing wall coefficient.

\begin{proposition}[Continuation and the variation needed for the angular estimate]\label{prop:lamantin-comparison-variation}
In dimension $3$, take the prepared vacuum data of Proposition~\ref{prop:lamantin-direction}, with $1<s_{\rm seed}<s<2$ and $\beta>2$. Use the billiard-time gauge on the doubled balls~\eqref{eq:elephant-radius}, with the observer, domain and local dependence hypotheses of Theorem~\ref{thm:elephant-centers}. Work up to the weaker tests of~\eqref{eq:lamantin-three-stops}, including $\mathcal H\leq 2b_L$ when the height is tested. On each interval on which the bootstrap bounds hold, assume the geometric, energy, free velocity and single-wall hypotheses of Proposition~\ref{prop:three-first-only}, including its error estimates, with $\Xi_{\vS}=\deltab\hder$. Use the logarithmic cutoff estimates~\eqref{eq:three-frozen-cutoff-range}--\eqref{eq:three-frozen-energy-tail} also at the old cutoff at an exit. Assume one of the following bounds uniformly on these intervals, including the comparison paths.
\begin{enumerate}
\item The weighted estimate~\eqref{eq:three-weighted-first-only} holds, for instance by~\eqref{eq:lamantin-log-entry} with the height test.
\item With the height test, the hypotheses on transfers in Proposition~\ref{prop:three-pairs} and the two estimates~\eqref{eq:lamantin-pair-direction}--\eqref{eq:lamantin-pair-gevrey} hold.
\item Without a height test, assume the same transfers and the directional estimate~\eqref{eq:three-pair-small} on completed reflections, with a fixed $\epsilon>0$. At every entrance, including the last one, assume the dyadic bound~\eqref{eq:three-profile-dyadic}. In particular the estimate for the full norm~\eqref{eq:three-pair-all} suffices in place of this bound.
\item Assume the transfers of Proposition~\ref{prop:three-pairs}. Require the two signed sums on the right of~\eqref{eq:three-pair-shear} and~\eqref{eq:three-pair-torsion} to be $o_L(1)$ at the center, uniformly through every observation, including within a passage. With the derivatives at the center $\Lambda_{i,*}$ of~\eqref{eq:log-center-sum}, assume
\begin{equation*}
 \sup_{D:\,\mathcal J_D\ne\varnothing}
 \frac{\log D}{\sqrt D\,\deltab\hder(l_{i_D})}
           \sum_{i\in\mathcal J_D}\Lambda_{i,*}=o_L(1).
\end{equation*}
Here $D$ is a dyadic time scale, $i_D$ is the first entrance in the interval, and one includes all entrances reached. For detection of small exits assume also, with $f_i=-u_i/C_i$ and $Z=\vatot$ at the center,
\begin{equation*}
 \sup_{r_j\leq t,\,A_j=1}\frac{\ell_{\log}(r_j)}{Z(r_j)}
   \Bigl|\sum_{\substack{i\leq j\\A_i=1}}
       f_i(x_*)[\ve_2(l_i)\log|C_i|](x_*)\Bigr|=o_L(1),
\end{equation*}
where the indices in this last test count completed reflections. One takes zero for an empty supremum.
\end{enumerate}
In each case one obtains the nonlinear improvements and finite endpoint estimate required in Theorem~\ref{thm:lamantin-three-stops}. In the third case one also has the shear estimate~\eqref{eq:lamantin-pair-W}. In the fourth case the additional test gives the conclusion of Lemma~\ref{lem:lamantin-last-update} under the initial and geometric margins of Corollary~\ref{cor:last-shear-update}. For a constrained variation $U'$ of initial norm at most one as in Proposition~\ref{prop:three-uniform-variation} and every fixed integer $k\geq0$, one has at fixed times
\bel{eq:lamantin-polylog-variation}
 \|\ehat^k U'(t)\|_{L^\infty(\Mcal_t)}
 \leq C_k\exp\bigl(C_k\ell_{\log}(t)^{2+\beta/2}\bigr).
\ee
The constants are independent of $L$, of the number of passages and of the endpoint. This implies~\eqref{eq:three-uniform-variation} on these intervals.
\end{proposition}

\begin{proof}
\noindent{\bf 1.} \emph{The nonlinear estimates.}
All the arguments in this step are used before estimating the measure of the stopped set. In the first case both tests~\eqref{eq:three-profile-budgets} follow from the weighted estimate as in Part~II. In the second case the proof of Proposition~\ref{prop:lamantin-pair-test} gives the second test and the replacement for the first test in Proposition~\ref{prop:three-pairs}. That proof uses only the deterministic bound on $\mathcal H$.

In the third case division by the protected coefficient costs $C\ell_k$ at the earlier entrance $k$. The later passages, including the portion of the last one already observed, cost at most $C\ell_k\mathfrak b_k$ by Lemma~\ref{lem:three-speed-tail}. We obtain the same bound for the two sums in~\eqref{eq:three-pair-shear}--\eqref{eq:three-pair-torsion} and the derivative contribution to~\eqref{eq:lamantin-pair-W-in} after multiplication by $\ell_i U_i$ and summation in $i$. Indeed, putting $D=2^j$ and using~\eqref{eq:lamantin-pair-count} with $Z\lesssim\sqrt D(1+j)^{\beta/2}$ and $\mathfrak b_k\lesssim Z/D$ on this interval, we have
\begin{equation*}
 \sum_k\ell_k^3\mathfrak b_k U_k\widetilde t_k^{1-\epsilon}
 \lesssim\sum_{j\geq j_0}2^{-j\epsilon}(1+j)^{3+\beta}=o_L(1).
\end{equation*}
For the shear we use the direction $\ve_2$ at wall $1$ also when the later passage is at wall $3$. The algebraic terms in Step~{\bf 2} of Proposition~\ref{prop:lamantin-pair-test} use only the logarithmic count and $\Xi_{\vS}(l_k)\lesssim\widetilde t_k^{5/6}$. This proves~\eqref{eq:lamantin-pair-W} without testing the height.

For the other test, the expansion following~\eqref{eq:three-pair-all} gives $\Lambda_{i,1}\lesssim\ell_i\widetilde t_i^{4/3-\epsilon}$ under that estimate. With $\deltab$ fixed and $i_D$ the first entrance of a nonempty interval, we obtain
\begin{equation*}
 \frac{\log D}{\sqrt D\,\deltab\hder(l_{i_D})}
       \sum_{i\in\mathcal J_D}\Lambda_{i,1}
 \lesssim 2^{-j\epsilon}(1+j)^{2+\beta/2}.
\end{equation*}
Here we used $\hder(l_{i_D})\asymp D^{5/6}$ and the bound on the number of entrances in~\eqref{eq:lamantin-pair-count}. The supremum tends to zero as $j_0$ increases. Alternatively one can use~\eqref{eq:three-profile-dyadic} directly. Neither calculation uses a future exit to estimate the full norm. In the fourth case each individual term in the sum of norms is $O(\widetilde t_i^{4/3})$. Hence $z_i\Lambda_{i,*}=o_L(1)$ by the choice of $D_0$. With $N$ large in Corollary~\ref{cor:log-center-test}, the logarithmic count absorbs the sum of the additive remainders in~\eqref{eq:log-center-comparison}. The second test of~\eqref{eq:three-profile-budgets} follows by the dyadic comparison~\eqref{eq:three-profile-dyadic}. The reverse implication uses the lower bound in~\eqref{eq:log-center-comparison}. In particular we need the first derivative estimate during preceding reflections only. The new coefficient is tested before it is propagated, also if its passage is never completed.

For the signed sums, restrict each earlier factor to the current ball. Its oscillation there is at most the radius times a fixed polynomial in the observation time by the shifted bounds, the active margin and the estimates for the integral on the observed portion. The radius in~\eqref{eq:elephant-radius} absorbs this polynomial even after multiplication by the square of the number of passages. Thus the two center estimates give the uniform bounds required by Proposition~\ref{prop:three-pairs}. For detection, the first signed sum protects $C_3$. At the last exit $r$ at wall $1$, the additional test and~\eqref{eq:last-shear-trace} give $\ell_{\log}(r)|\vS_1{}^3(r,x_*)|/Z(r)=o_L(1)$. The same holds at $t_0$ when there is no such exit. Corollary~\ref{cor:last-shear-update} bounds all later changes up to the next update. It needs no uniform absolute sum of the changes of $S$ over the whole history. None of the four cases uses an angular probability bound.

Apply Proposition~\ref{prop:three-first-only} with $\alpha=1$ and the exponents chosen there. The second test gives $1+\ell_{\log}H_{\rm prof}=o_L(\Xi_{\vS})$, including on the part of the last passage already reached. It also bounds the first derivatives needed for the velocity and the position by Step~{\bf 3} of its proof. The first test or its replacement gives $o_L(1)$ changes for the components required to stay bounded. The frame and inverse frame have the same strict improvement by the summable wall integrals~\eqref{eq:three-causal-tail}. The higher shifts are polynomial by~\eqref{eq:velocity-shifts} and the cutoff estimate, using the old cutoff before admitting new orders. Thus these are improvements at a possible first loss of a bootstrap bound. On the balls the weaker central tests give the spatial margins of Step~{\bf 1} of Theorem~\ref{thm:lamantin-three-stops}. At a finite endpoint the bounds through order two give~\eqref{eq:finite-geometric-test}. The radius is positive, $-(2r)'=6\ell$ exceeds the speed bound $2\ell$ in~\eqref{eq:elephant-radius}, and Theorem~\ref{prop:two-restart} applies under the stated domain hypotheses. This argument gives regularity up to contact and does not extend the comparison beyond the first parameter at which the required bounds cease to hold.

\vskip.2cm
\noindent{\bf 2.} \emph{Orders above the cutoff.}
Write $x=2+t$ and use the variation radius $z_1=c x^{-D}$ of the energy estimate~\eqref{eq:three-var-energy-all}. We check the dependence of~\eqref{eq:three-logarithmic-variation} on the enlarged reference bounds in Step~{\bf 1}. The nonlinear bounds at $z=x^{-D_0}$ through three fixed shifts are polynomial by Step~{\bf 1}. The power can depend on $D_0$. An inverse total velocity costs at most a polynomial by the radial estimates. At order zero the Hamiltonian bound $|C_A|e^{-w_A\cdot\va}\lesssim\vbtot$ controls the dominant terms, and the frame commutator contains $e^{-\hsub}$. For the positive orders of the coefficients in Lemma~\ref{lem:energy-coefficient-structure}, conversion of frame~\eqref{eq:frame-derivative-conversion} and reduction of the radius give a factor $C e^{\sigma_1}z_1/z$ times a fixed polynomial in $x$. Choosing $D$ after these powers gives the bound $Cx^{-2}$ for the coefficient sums preceding~\eqref{eq:three-var-energy-all}. The loss $D/x$ absorbs the commutator~\eqref{eq:energy-radius-cost}. Thus the energy argument there applies with the larger amplitudes from Step~{\bf 1}.

Take $e^{\sigma_1}z_1(t_0)<R_0/4$. The conversion of the initial norm costs at most $Ce^{CL}$ as in Proposition~\ref{prop:three-uniform-variation}. In the recovery by Lemma~\ref{lem:missing-orders}, the logarithm of this cost together with $C_0a_*+\log^+(1/r)$ and any fixed multiple of $\log x$ is $o(K)$ by~\eqref{eq:three-frozen-cutoff-range}. The gap $\sigma_1$ therefore gives~\eqref{eq:three-frozen-variation-tail} uniformly in $L$, also at a left trace. For the variation we use the energy starting at total order $K-1$, with the old value of $K$ on the entering side of a jump. The fixed shift by one is absorbed by the same gap. Below the cutoff each fixed shift costs at most a fixed power of $K^s/z_1$, hence a polynomial in $x$.

\vskip.2cm
\noindent{\bf 3.} \emph{Orders below the cutoff and the number of passages.}
Set $V(v)=1+\|U'(v)\|_{G^\infty_{s,z_1(v)}}$. On an observed part $[l_i,v_i]$ put $V_i^*=\sup_{l_i\leq v\leq v_i}V(v)$. The varied single-wall calculation leading to~\eqref{eq:position-coarse-variation} gives, with fixed $m,c_1>0$,
\begin{equation*}
 V_i^*\leq C\widetilde t_i^m V(l_i)
       +C\widetilde t_i^m e^{-c_1\widetilde t_i^{1/6}}V_i^* .
\end{equation*}
Indeed the shifts in the discarded terms of Lemma~\ref{lem:linearized-wall-remainder} have the bounds of Step~{\bf 2}. The inverse incoming normal speed and the inverse active coefficient cost at most $C\widetilde t_i^{5/6}$ and $C\ell_i$, respectively. For the main terms of Proposition~\ref{prop:linear-local-trajectories} we differentiate $\mu\tanh X$ through the turn and use the varied primitive~\eqref{eq:upper-primitive} only up to $v_i$. The derivative of that primitive in the transfer costs a fixed shift at entry and at each insertion of an error. The duration is polynomial. These are precisely the factors used in the estimate, with no division by the velocity at the turn.

The last term is absorbed from the first entrance since $\widetilde t_i\gtrsim L^2$. The same argument on a free piece cut at dyadic endpoints first integrates the velocity and then the position, again at polynomial cost. There are at most $C(\qnum(t)+\log t)$ pieces in total. The initial $V(t_0)$ is uniformly bounded. Taking logarithms of the product of the polynomial factors, we obtain by Corollary~\ref{cor:logarithmic-bounce-count}
\begin{equation*}
 \log V(t)\lesssim (\qnum(t)+\log t)\log t
             \lesssim (\log t)^{2+\beta/2}.
\end{equation*}
A last fixed shift costs another polynomial, proving~\eqref{eq:lamantin-polylog-variation}. This bound suffices for the error terms in~\eqref{eq:lamantin-direction-variation}, since $(1+\log D_{\rm r})^{2+\beta/2}=o(D_{\rm r}^{1/3})$ at radial scale $D_{\rm r}$. It gives no polynomial bound of the form~\eqref{eq:three-weak-var} for the variation of the active coefficient.
\end{proof}

\section{Comparison of trajectories with a common sequence of reflections}\label{sec:three-compare}
\subsection{Longitudinal variation at a fixed direction of the billiard}
\label{subsec:lamantin-longitudinal}

\paragraph{Variation of the speed at a fixed direction.}
We now compare the contributions of two sets of initial data to the first small exit in Theorem~\ref{thm:lamantin-three-stops}. In the original parameters $(\theta,\eta)$ of~\eqref{eq:elephant-joint-initial}, varying $\eta$ changes the speed and its spatial derivative. Even a small change in the direction of the unfolded velocity can affect a late observation. We therefore fix the corrected direction at the start of a radial interval before varying $\eta$. On a regular branch, scalar normalization makes the leading contribution of the spatial derivative of the velocity independent of the longitudinal parameter at a free observation. We will apply this calculation to the first small exit, with the original joint measure.

Here and in Section~\ref{subsec:lamantin-common-word} below we use the hypotheses on the developments, comparison paths, transfers and wall protection in Theorem~\ref{thm:lamantin-three-stops}. In place of the weighted estimate for the incoming derivatives we may use any of the other alternatives in Proposition~\ref{prop:lamantin-comparison-variation}, with their stated transfer and detection assumptions. For the second and third alternatives detection follows from~\eqref{eq:lamantin-pair-W}. For the fourth it follows directly from Corollary~\ref{cor:last-shear-update}. For the probability estimate we require measurability of the reached observations. The argument below dispenses with the differentiable parametrization of the exits and the density of their values used in Proposition~\ref{prop:lamantin-level-mass}. We also allow the additional stop of Proposition~\ref{prop:lamantin-height-test}, with its corresponding hypotheses or the directional estimates of Proposition~\ref{prop:lamantin-pair-test}. Under the hypotheses of Proposition~\ref{prop:lamantin-comparison-variation} the nonlinear improvements and the fixed-time variation~\eqref{eq:three-uniform-variation} follow from the preceding argument. We use these bounds and the differentiated free and single-wall estimates in the proofs of Propositions~\ref{prop:lamantin-direction} and~\ref{prop:lamantin-concentration}. The statements concern only the histories reached before or at the stop. We take $L$ large and $L\leq B_L\leq\exp(\sigma_0 L^{1/3})$, decreasing $\sigma_0>0$ if necessary. In the preparation of Proposition~\ref{prop:lamantin-direction} we take the errors in the two parameters, through one parameter derivative and two fixed spatial derivatives of the initial fields, at most $e^{-L}$. This is possible for each fixed $L$ by the approximation in its proof. Each of the two parameter derivatives is uniformly bounded in the initial norm of Proposition~\ref{prop:three-uniform-variation}. All centers use this same preparation.

Write $P=P_y$ for the fixed unit position of the unperturbed data at the center $y=x_*$. Denote by $\varphi_D$ a local angular coordinate, measured by arc length, of $\omega_D$ at the first radius reached in $[D,2D)$. Let $N$ be a unit spacelike vector orthogonal to $P$ and $\omega_D$. We choose its sign on the initial arc so that its pairing with the derivative of the leading null direction with respect to $\theta$ is positive. We continue this choice to a neighborhood of the arc. We also write
\bel{eq:lamantin-eta-derivative}
 \mathcal D=\partial_\eta-
 \frac{\partial_\eta\varphi_D}{\partial_\theta\varphi_D}\,\partial_\theta,
 \qquad h(v)=2v_{\rm tot}+v^1,\qquad
 Q=ST-2\ve_3h(\vb).
\ee
Here $Q$ is the corrected product~\eqref{eq:corrected-product-three}. The derivative $\mathcal D$ acts on the data at fixed center and fixed noises. The vector $N$ depends only on the center and $\varphi_D$.

\begin{lemma}[The joint law at the start of a radial interval]\label{lem:lamantin-angular-coordinate}
On each regular branch reaching $[D,2D)$ one has
\bel{eq:lamantin-angular-coordinate}
 |\partial_\theta\varphi_D|\asymp1,\qquad
 |\partial_\eta\varphi_D|\leq C e^{-c L^{1/3}} .
\ee
At fixed center and noises, the map $(\theta,\eta)\mapsto(\varphi_D,\eta)$ on the reached set is injective, also across parameter cells. With the original weights of the cells the joint measure in these coordinates is bounded by $C\,d\varphi_D\,d\eta\,d\mu_L$, where $\mu_L$ is a probability law for the center and the noises. The bound is uniform in $D$ and $L$.
\end{lemma}

\begin{proof}
For the exact family~\eqref{eq:elephant-seed} the leading velocity at the center is $m p_\theta(u)$ with $u=y^3$ and $p_\theta(u)=p(\theta+Lu/B_L)$. Its projected direction is independent of $\eta$, and its angular derivative in $\theta$ is bounded above and separated from zero. The initial error through one parameter derivative is exponentially small by~\eqref{eq:elephant-small-root} and the chosen approximation. Each change of direction through a preceding radial interval of scale $D'$ costs $O(\exp(-c(D')^{1/3}))$ through one parameter derivative. Indeed~\eqref{eq:lamantin-direction-variation} applies, including the endpoint terms, and $2\delta<1/3$. Summing from $D'\asymp L$ proves~\eqref{eq:lamantin-angular-coordinate}.

We realize the finite mixture on a common probability space by drawing one noise for each cell with its prescribed law and using only the noise of the cell containing the parameter. This leaves its distribution unchanged. For fixed $\eta$ and these noises the lower Lipschitz bound in Step~{\bf 4} of Proposition~\ref{prop:lamantin-concentration} applies across all reached parameter intervals by Step~{\bf 2} of Theorem~\ref{thm:lamantin-three-stops}. This proves injectivity. Before the change of variables, the uniform density on a cell times its mixture weight is bounded independently of its area, also after the restriction to the middle intervals. For any interval of angles, its preimage at fixed $\eta$ and noises has diameter at most a constant times the length of the interval. Covering a measurable set of angles by intervals and then integrating in the remaining variables gives the claimed domination. This argument also covers boundary points of the reached set and involves no division by its mass.
\end{proof}

\paragraph{The sign of the initial variation.}
For each free observation $v$ up to the end of the chosen radial interval, let $U_v$ be the product of the preceding reflections, with $U_{t_0}$ the identity. Use the same $N$ from~\eqref{eq:lamantin-eta-derivative} even at earlier times. Define
\bel{eq:lamantin-transverse-scale}
 \mathfrak a(v)=B_L G\bigl(U_v^{-1}\ve_3(v)\vb(v),N\bigr),
 \qquad
 \mathfrak w(v)=\frac{Q(v)}{2\mathfrak a(v)} .
\ee
The bounds below justify the division. In particular the normalization uses the spatial derivative of the velocity and involves neither of the individual wall coefficients in the denominator.

\begin{proposition}[Longitudinal derivative of the initial corrected product]\label{prop:lamantin-initial-slope}
In dimension $3$, use the prepared data and the direction at a reached radial interval as above. At the initial time one has $\mathfrak a(t_0)\asymp1$ and
\bel{eq:lamantin-initial-slope}
 \mathcal D\mathfrak w(t_0)=
 \frac{m(u)\bigl(p_{\theta,3}(u)-3-p_{\theta,1}(u)\bigr)}
      {\mathfrak a(t_0)}
 +O(e^{-c L^{1/3}}).
\ee
In particular there are constants $c_*,C_*>0$ independent of the center, the radial interval and the initial scales such that
\bel{eq:lamantin-initial-sign}
 -C_*/L\leq\mathcal D\mathfrak w(t_0)\leq-c_*/L .
\ee
\end{proposition}

\begin{proof}
\noindent{\bf 1.} \emph{The transverse scale.}
On the exact family $E_0=\ve_3(t_0)$ acts as $\partial_u$ on the scalar data. The derivative of the leading velocity is
\begin{equation*}
 \partial_u(mp_\theta)=m(L/B_L)\partial_\theta p_\theta+\eta m p_\theta .
\end{equation*}
The initial direction and $\omega_D$ differ by $O(e^{-c L^{1/3}})$ by the preceding proof. Thus $G(p_\theta,N)=O(e^{-cL^{1/3}})$, while $G(\partial_\theta p_\theta,N)$ is positive and bounded below on the arc. Indeed the derivative of the normalized null direction is a nonzero multiple of the oriented unit tangent and the normalization is bounded above and below. Since $mL\asymp1$, multiplication by $B_L$ gives $\mathfrak a(t_0)\asymp1$. The error is still exponentially small for sufficiently small $\sigma_0$. At fixed $\theta$ one has $(\partial_\eta-u)\partial_u(mp_\theta)=mp_\theta$. Since $\mathcal D N=0$, Lemma~\ref{lem:lamantin-angular-coordinate} and the initial approximation now give
\bel{eq:lamantin-initial-scale}
 (\mathcal D-u)\mathfrak a(t_0)=O(e^{-c' L^{1/3}}).
\ee
In this formula $\mathcal D-u$ means differentiation followed by subtraction of $u$ times the original function.

\vskip.2cm
\noindent{\bf 2.} \emph{The numerator.}
The bracket of the initial frame gives $T(t_0)=1$ on the exact family. In~\eqref{eq:elephant-momentum} the first term of $S/2$ is $\kappa L b$ with $b=m(p_{\theta,1}-p_{\theta,2})+O(Le^{-L})$. The leading term is annihilated by $\partial_\eta-u$. Since $\partial_\eta m=um$, differentiating the other term and the velocity correction gives
\begin{equation*}
 \begin{aligned}
 (\partial_\eta-u)\partial_u\bigl(m(p_{\theta,3}-1)\bigr)
     &=m(p_{\theta,3}-1),\\
 (\partial_\eta-u)\partial_u h(mp_\theta)&=m(2+p_{\theta,1}).
 \end{aligned}
\end{equation*}
The errors of~\eqref{eq:elephant-small-root} and the projection errors remain exponentially small through these derivatives. The coefficient of $\partial_\theta$ in $\mathcal D-\partial_\eta$ costs $O(e^{-c L^{1/3}})$ by~\eqref{eq:lamantin-angular-coordinate}. Subtracting the two identities and using~\eqref{eq:lamantin-initial-scale} in the quotient rule proves~\eqref{eq:lamantin-initial-slope}. Finally $|p_{\theta,k}|\leq1$ gives $p_{\theta,3}-3-p_{\theta,1}\leq-1$. This proves~\eqref{eq:lamantin-initial-sign}.
\end{proof}

\paragraph{A variation of the spatial derivative of the direction.}
The factor $L^{-1}$ in~\eqref{eq:lamantin-initial-sign} comes from the longitudinal part of the initial derivative. We now vary the transverse part as well. This gives a derivative separated from zero uniformly in $L$, without changing the order of magnitude of the transverse pairing.

\begin{proposition}[A uniform initial derivative at fixed corrected direction]\label{prop:lamantin-uniform-slope}
In dimension $3$, let $1<s_{\rm seed}<s<2$ and $\beta>2$. In the preparation of Proposition~\ref{prop:lamantin-direction} one can include a third parameter $\nu\in[1/2,1]$ in the same finite mixture, replacing the argument of the initial Kasner arc by
\bel{eq:lamantin-variable-slope}
 \sigma=\theta+\nu Lu/B_L,\qquad p_\theta(u)=p(\sigma).
\ee
The initial margins and the estimates $\sqrt{\zeta_i}\asymp B_L^{-1}$ on the bootstrap interval are uniform in $\nu$. One can keep $B_L$ in the count and use a single law for all centers. Under the stopped comparison estimates of Lemma~\ref{lem:lamantin-angular-coordinate}, the joint measure at any reached radial interval is bounded by $C\,d\varphi_D\,d\eta\,d\nu\,d\mu_L$.

On each regular branch let $\mathcal D_\nu$ denote differentiation with respect to $\nu$ at fixed $\varphi_D,\eta$, center and noises. With $A=\mathfrak a(t_0)$ the two initial quantities satisfy
\bse
\bel{eq:lamantin-slope-normalization}
 A=Lm\,\nu\,G(p'(\sigma),N)+O(e^{-cL^{1/3}}),
 \qquad
 \mathfrak w(t_0)=
 \frac{\kappa\bigl(p_1(\sigma)-p_2(\sigma)\bigr)}
      {\nu\,G(p'(\sigma),N)}+O(L^{-1}),
\ee
\bel{eq:lamantin-slope-sign}
 \mathcal D_\nu\mathfrak w(t_0)=
 -\frac{\kappa\bigl(p_1(\sigma)-p_2(\sigma)\bigr)}
       {\nu^2 G(p'(\sigma),N)}+O(L^{-1})\leq -c_1<0 .
\ee
\ese
The constant $c_1$ is uniform over the chosen arc, centers, cells, scales and observation intervals.
\end{proposition}

\begin{proof}
\noindent{\bf 1.} \emph{The constrained family and its projection.}
For each $\nu$ the new arc is the one used in Proposition~\ref{prop:lamantin-direction} with $B_L/\nu$ in place of $B_L$. Choose $\sigma_0$ smaller than the exponent allowed there, so that even $2B_L$ lies in its range for $L$ large. The free functions in~\eqref{eq:elephant-seed} and~\eqref{eq:elephant-momentum} still solve the momentum constraints. The scalar equation~\eqref{eq:elephant-hamiltonian} is solved with the new spatial derivative. All its estimates hold on a common complex neighborhood after a fixed reduction of the spatial ball and the parameter rectangle, since $\nu L/B_L\leq1$ and the strict inequalities on the arc persist. In particular~\eqref{eq:elephant-small-root} holds through differentiation in $\nu$ as well. At the initial time the leading transverse squared norm is $m^2(\nu L/B_L)^2|p'(\sigma)|^2$. The transport proof in Proposition~\ref{prop:lamantin-direction} gives the claimed comparison with $B_L^{-2}$. All uses of this comparison to deduce the small directional count allow fixed comparison factors by reducing $\epsilon$.

Use boxes in $(\theta,\eta,\nu)$ in the finite approximation of Proposition~\ref{prop:elephant-joint-law}, with weights proportional to their volumes. The approximation and the derivative estimates used there apply to each of the three parameter derivatives on this compact box. At a fixed $L$ one may first choose the mesh to lie in the projection neighborhoods and then reduce the noise and approximation errors on each box. At fixed $L$ choose the errors smaller than both the prescribed accuracy and a sufficiently small multiple of the mesh in the initial norm. Restricting to the middle halves of the three intervals costs at most eight in the density. For fixed $\eta,\nu$ the paths between angular parameters have exactly the length bounds of Proposition~\ref{prop:lamantin-direction}. At fixed $\nu$ the initial two-coordinate map still has the triangular limit in~\eqref{eq:elephant-longitudinal}, with longitudinal derivative one. Thus the original angular and longitudinal density estimate holds after integration in $\nu$. The change of variables in Lemma~\ref{lem:lamantin-angular-coordinate} now leaves $\nu$ fixed as well. Each finite Fourier translation and restriction of the noise is absolutely continuous with respect to the corresponding original conditioned law. Integration over the box preserves this property, and the construction of the boxes is independent of the sampled center.

\vskip.2cm
\noindent{\bf 2.} \emph{Differentiation at fixed angle.}
The leading direction at $P$ depends on $\sigma$ alone, even though $m$ depends also on $\theta$. The estimates of Lemma~\ref{lem:lamantin-angular-coordinate} on the increments apply to $\partial_\nu$ since this parameter has bounded initial cost. Hence
\bel{eq:lamantin-slope-direction}
 \mathcal D_\nu=\partial_\nu-
     \frac{\partial_\nu\varphi_D}{\partial_\theta\varphi_D}\partial_\theta,
 \qquad
 \frac{\partial_\nu\varphi_D}{\partial_\theta\varphi_D}
       =\frac{Lu}{B_L}+O(e^{-c L^{1/3}}).
\ee
Thus $\mathcal D_\nu\sigma=O(e^{-c L^{1/3}})$ and $\mathcal D_\nu N=0$. In particular the error in replacing $G(p(\sigma),N)$ by zero is exponentially small through this derivative. Pairing $\partial_u(mp(\sigma))$ with $N$ proves the formula for $A$, including its first derivative, upon reducing $\sigma_0$ as before.

\vskip.2cm
\noindent{\bf 3.} \emph{Cancellation of the common speed.}
The momentum constraint and the formula for $Q$ give, in value and through one $\mathcal D_\nu$ derivative,
\begin{equation*}
 Q(t_0)/2=\kappa Lm\bigl(p_1(\sigma)-p_2(\sigma)\bigr)+O(L^{-1}).
\end{equation*}
Indeed all the terms with $\partial_u m$ or $m\partial_u p$ are $O(L^{-1})$ in both estimates. Division by $A\asymp1$ cancels $Lm$ before differentiation. The only leading dependence on $\nu$ is then the factor $1/\nu$. This proves~\eqref{eq:lamantin-slope-normalization} and~\eqref{eq:lamantin-slope-sign} since $\kappa(p_1-p_2)>0$ on the compact arc.
\end{proof}

\paragraph{Transport of the spatial derivative of the velocity.}
We keep the direction of the last radial interval in~\eqref{eq:lamantin-transverse-scale}. The same choice at all earlier observations allows us to sum the changes of $\mathfrak a$ without differentiating the product of the reflection matrices. On a given regular history $U_v$ is piecewise constant. We use $d_v=\rho(v)$ and allow the fixed exponent $p$ of $1+\log d_v$ to increase in estimates.

\begin{lemma}[Transport of the transverse component]\label{lem:lamantin-transport-scale}
Assume the bounds on the stopped interval specified at the beginning of this subsection. At all free observations $v$ up to the observation in $[D,2D)$ one has
\bse
\bel{eq:lamantin-scale-bounds}
 \mathfrak a(v)\asymp1,\qquad
 |\mathfrak a(v)-\mathfrak a(w)|
 \lesssim e^{-cL^{1/3}} d_w^{-1}(1+\log d_w)^p
 \quad(t_0\leq w\leq v,\ w\text{ free}).
\ee
At the same observations the actual product satisfies
\bel{eq:lamantin-scale-product}
 \frac{(ST)(v)}{2\mathfrak a(v)}
   =\mathfrak w(v)+\frac{h(U_vN)}{B_L}
        +O\bigl(d_v^{-1}(1+\log d_v)^p\bigr).
\ee
\ese
These estimates hold uniformly in the last interval, including at a completed exit at which the outgoing coefficient vanishes.
\end{lemma}

\begin{proof}
\noindent{\bf 1.} \emph{The two horizontal derivatives.}
Write $Y_k(v)=U_v^{-1}\ehat_k\vb(v)$, with the spatial derivative taken at a fixed time. For free observations $w\leq v$, Step~{\bf 2} of Proposition~\ref{prop:lamantin-direction} gives
\bel{eq:lamantin-fixed-transport}
 |Y_k(v)-Y_k(w)|\lesssim e^{-c d_w^{1/3}} .
\ee
Indeed at each complete reflection the matrices in the leading term cancel. Transport of the error by $U^{-1}$ costs a polynomial, and summing the exponential estimates on the passages and the free flights costs only a polynomial on doubled intervals. The exact initial data are functions of $u$ alone in the frame of Proposition~\ref{prop:three-start}. The first two reference fields annihilate these functions. The prescribed accuracy of the projected data therefore gives
\begin{equation*}
 |Y_1(v)|+|Y_2(v)|\lesssim e^{-cL^{1/3}},
 \qquad |Y_3(v)|\lesssim L^{-1}.
\end{equation*}

\vskip.2cm
\noindent{\bf 2.} \emph{The third field.}
Write $\ve_3=\ehat_3+P^1\ehat_1+P^2\ehat_2$. The coefficient of $\ehat_3$ is one by the triangular frame equations. By~\eqref{eq:three-transfer-table} only a reflection at wall $3$ changes $\ve_3$ to leading order, by $I\ve_2$. By the bound for $C_3$ and the normal speed estimate, the sum of the changes of $P^1,P^2$ after $w$ is bounded by $C d_w^{-1}(1+\log d_w)^p$, including the accumulated free errors. In
\begin{equation*}
 U_v^{-1}\ve_3(v)\vb(v)=Y_3(v)+P^1(v)Y_1(v)+P^2(v)Y_2(v)
\end{equation*}
each change of a frame component is multiplied by one of the two small horizontal derivatives. The changes of the $Y_k$ themselves satisfy~\eqref{eq:lamantin-fixed-transport}. We multiply by $B_L$ and pair with $N$, which has bounded components. Since $d_w\gtrsim L$, both contributions satisfy the second estimate of~\eqref{eq:lamantin-scale-bounds} upon decreasing $\sigma_0$ and $c$. The first follows by comparison with $\mathfrak a(t_0)$.

\vskip.2cm
\noindent{\bf 3.} \emph{The component parallel to the velocity.}
Put $p_*=\lambda(P+\omega_D)$ as in the proof of Lemma~\ref{lem:lamantin-cusp-mass}, with $\lambda\asymp L^{-1}$. The free velocity comparison gives $U_v^{-1}\vb(v)=p_*+O_M(d_v^{-M})$ for each fixed order of decay. The differentiated null constraint at the free observation gives the same rapid bound for the pairing of $U_v^{-1}\ve_3(v)\vb(v)$ with $p_*$. Thus, resolving the vector in the orthonormal basis $P,\omega_D,N$, we have
\begin{equation*}
 U_v^{-1}\ve_3(v)\vb(v)
   =\frac{\mathfrak a(v)}{B_L}N+b(v)p_*+\text{a rapidly decreasing error},
 \qquad |b(v)|\lesssim1 .
\end{equation*}
Indeed the unfolded vector is $O(L^{-1})$ by Steps~{\bf 1} and~{\bf 2}. Dividing the constraint error by $\lambda$ costs at most $CL$. After folding, $|U_v p_*|\lesssim d_v^{-1}(1+\log d_v)^p$, and $U_v$ costs at most a polynomial on the error. Applying $h$ and using $ST/2=Q/2+\ve_3h(\vb)$ proves~\eqref{eq:lamantin-scale-product}.
\end{proof}

\paragraph{The signed sum after an earlier free time.}
The next estimate uses values of the transfers before taking a parameter derivative. This order of operations is useful since a bound for the derivative of a small error need not be small. For free times $w\leq v$ write
\bel{eq:lamantin-truncated-longitudinal}
 \mathcal W(w,v)=\mathfrak w(w)+
    \frac{1}{\mathfrak a(w)}
        \sum_{\substack{w\leq l_i<r_i\leq v\\ A_i=1,2}}
                   |u_i|E_iG_i .
\ee
Here and in the remaining sums over passages in this subsection we count only completed reflections. Direct passages contribute rapidly decreasing errors, as on a free flight. If a reflection at wall $1$ or $2$ ends at $v$ and starts at or after $w$, its term uses the coefficient protected during that reflection.

\begin{proposition}[A signed expression for a small outgoing coefficient]\label{prop:lamantin-signed-output}
On the stopped developments of Lemma~\ref{lem:lamantin-transport-scale} assume in addition the free bounds and transfers of Lemma~\ref{lem:lamantin-summable-algebraic} through the current exit. For any free $w\leq v$ as above one has
\bel{eq:lamantin-signed-output}
 \Bigl|\frac{(ST)(v)}{2\mathfrak a(v)}
           -\mathcal W(w,v)-\frac{h(U_vN)}{B_L}\Bigr|
     \lesssim d_w^{-1}(1+\log d_v)^p .
\ee
Fix $2^j\leq 2+v<2^{j+1}$ and $v=r_i$ with $A_i=1,2$. Let $C^+(v)=C_{A_i}(v,x_*)$ be the protected coefficient. For a fixed integer $q>p+3$, take $w$ to be the first free observation at or after reaching radius $(1+j)^q$ whenever this radius lies between the initial radius and $d_v$. If the prescribed radius lies below the initial one, take $w=t_0$. If~\eqref{eq:lamantin-small-exit} holds, then
\bel{eq:lamantin-narrow-band}
 \Bigl|\mathcal W(w,v)+\frac{h(U_vN)}{B_L}\Bigr|
      \leq C\,\frac{|C^+(v)|}{1+j}.
\ee
On each regular branch at fixed $\varphi_D$, the derivative of the expression inside the bars is precisely $\mathcal D\mathcal W(w,v)$, including the dependence of the observation times.
\end{proposition}

\begin{proof}
\noindent{\bf 1.} \emph{Summing the changes of the numerator.}
The calculation of~\eqref{eq:lamantin-two-terms} applies also with two free endpoints. At wall $1$ the leading derivative in the change of $ST/2$ is $(T/2)E_i(u_i/C_i)=E_i u_i-u_i E_iG_i$, and at wall $2$ the same formula holds with $S$ in place of $T$. The term $E_i u_i$ is canceled by the change of $\ve_3h(\vb)$. At wall $3$ the velocity correction for a fixed field is invariant under reflection. The estimate~\eqref{eq:lamantin-algebraic-tail} for the algebraic contributions and the change of the third field gives
\bel{eq:lamantin-numerator-sum}
 \frac{Q(v)-Q(w)}{2}
   =\sum_{\substack{w\leq l_i<r_i\leq v\\ A_i=1,2}}|u_i|E_iG_i
          +O\bigl(d_w^{-1}(1+\log d_w)^p\bigr).
\ee
There is no terminal derivative of the outgoing coefficient. We divide by $\mathfrak a(w)$ and replace $Q(v)/(2\mathfrak a(w))$ by $\mathfrak w(v)$. The second estimate of~\eqref{eq:lamantin-scale-bounds} and $|Q(v)|\lesssim(1+\log d_v)^p$ bound the cost by $C d_w^{-1}(1+\log d_v)^{p'}$. In particular the change of scale multiplies the actual terminal value and does not multiply the sum of absolute values of its increments. Inserting~\eqref{eq:lamantin-scale-product} proves~\eqref{eq:lamantin-signed-output} after increasing $p$.

\vskip.2cm
\noindent{\bf 2.} \emph{The last observation.}
If the prescribed radius lies inside a passage, take its exit for $w$. It has been reached since $v$ is free. The remainder in~\eqref{eq:lamantin-signed-output} is $O((1+j)^{-3})$. At $v$ we have $ST/2=2C^+(v) Z_i^+$. The protected component has modulus at least $c/(1+j)$ by the entrance margin and its variation during the passage. This absorbs the remainder into the right-hand side of~\eqref{eq:lamantin-narrow-band}. The small exit test gives the rest. On a branch the matrix $U_v$ is constant, and $N$ is fixed when $\varphi_D$ is fixed. Their contribution in~\eqref{eq:lamantin-narrow-band} therefore has zero derivative. Only the explicit expression defining the interval has been differentiated.
\end{proof}

\paragraph{Keeping all three source terms.}
For the weaker bounds of Part~II we keep the algebraic contributions in the transfer. With $\chi_i$ given by~\eqref{eq:three-source-terms}, define at a completed exit $v$ and a free observation $w\leq v$
\bel{eq:lamantin-full-source}
 \mathcal W_{\rm all}(w,v)=\mathfrak w(w)-
     \frac{1}{\mathfrak a(w)}
        \sum_{w\leq l_i<r_i\leq v}u_i\chi_i .
\ee
Here the sum includes reflections at wall $3$. At that wall it contains the change of frame as well as the change of shear. Only at walls $1,2$ does a logarithmic derivative along $\ve_3$ enter this expression.

\begin{lemma}[Estimate at a small exit with all three walls]\label{lem:lamantin-full-source}
Use the hypotheses of Lemma~\ref{lem:lamantin-transport-scale} and the transfers~\eqref{eq:three-cancellations} on completed reflections, with rapidly decreasing errors there and on direct passages and free flights. Let $v$ satisfy~\eqref{eq:lamantin-small-exit} with $2^j\leq 2+v<2^{j+1}$. For a sufficiently large fixed $q$ take any free observation $w\leq v$ with $d_w\geq c(1+j)^q$, where $c>0$ is fixed. Then one has
\bel{eq:lamantin-full-band}
 \Bigl|\mathcal W_{\rm all}(w,v)+\frac{h(U_vN)}{B_L}\Bigr|
       \lesssim\frac{|C^+(v)|}{1+j}.
\ee
No upper estimate for the individual shear and torsion components at free times is needed beyond the bounds required for the transfers.
\end{lemma}

\begin{proof}
Summing the change of the corrected product~\eqref{eq:three-cancellations} before taking absolute values gives, for any fixed $M$,
\begin{equation*}
 \mathcal W_{\rm all}(w,v)=\frac{Q(v)}{2\mathfrak a(w)}+O_M(d_w^{-M}).
\end{equation*}
Indeed the errors are summable on the doubled radial intervals by the logarithmic count. The lower limit $w$ is important here. An error depending only on $L$ cannot be absorbed into the exit threshold for every $j$ at fixed $L$.

Put $R=\mathfrak a(v)/\mathfrak a(w)$. Inserting the product identity~\eqref{eq:lamantin-scale-product} at $v$ gives
\begin{equation*}
 \mathcal W_{\rm all}(w,v)+\frac{h(U_vN)}{B_L}
 =\frac{(ST)(v)}{2\mathfrak a(w)}
   +(1-R)\frac{h(U_vN)}{B_L}
   +O_M\bigl(d_v^{-1}(1+j)^p+d_w^{-M}\bigr).
\end{equation*}
The vector $U_vN$ is a unit tangent vector at $U_v\Gamma(\tau(v))$. Its Euclidean norm is bounded by a constant times the total component of that point, by resolving it in a Lorentz frame. The phase estimate~\eqref{eq:lamantin-common-phase} and the ridge bound therefore give $|h(U_vN)|\lesssim(1+j)^{\beta/2}$. By~\eqref{eq:lamantin-scale-bounds} we have $|1-R|\lesssim d_w^{-1}(1+j)^p$. Choose $q>p+\beta/2+3$. The last two contributions are $O((1+j)^{-3})$. At the exit, $(ST)(v)/2=2C^+(v)Z_i^+$ and $|C^+(v)|\gtrsim(1+j)^{-1}$. The small exit test now proves~\eqref{eq:lamantin-full-band}. In particular the change of scale has been applied to the geometric term alone, even if some intermediate products are large.
\end{proof}

\paragraph{Comparison of different branches at the same corrected direction.}
The differential estimate~\eqref{eq:lamantin-slope-sign} is local. For the probability estimate we need to compare two initial data even if the parameters between them stop earlier. We use the angular paths of Proposition~\ref{prop:lamantin-direction} with both $\theta$ and $\nu$ allowed to vary.

\begin{lemma}[Separation of the initial values on the entire reached set]\label{lem:lamantin-slope-secant}
In Proposition~\ref{prop:lamantin-uniform-slope} the approximation can be chosen so that for fixed center, noises, $\eta$, radial interval and $\varphi_D$, and any two reached parameters with $\nu_1<\nu_2$, one has
\bel{eq:lamantin-slope-secant}
 \mathfrak w_2(t_0)-\mathfrak w_1(t_0)
       \leq -c_2(\nu_2-\nu_1),\qquad c_2>0 .
\ee
Here $c_2$ is uniform. At this stage the terminal chambers need not agree.
\end{lemma}

\begin{proof}
\noindent{\bf 1.} \emph{The initial angle.}
Choose a common mesh with bounded aspect ratios before taking the middle boxes. In distinct boxes require the approximation error relative to the exact data to be at most $e^{-L}$ times the mesh size, also along the short connecting paths to the exact family. At fixed $L$ this is possible by shrinking the noise events in the proof of Proposition~\ref{prop:lamantin-direction}. Put $s=|\theta_2-\theta_1|+|\nu_2-\nu_1|$. Within a box we use the parameter segment. Between boxes the two paths to the exact family and the intervening exact segment have total initial length at most $Cs$, since different middle boxes are separated by a fixed fraction of the mesh. Lemma~\ref{lem:elephant-buffer} therefore bounds the difference of the accumulated angular increments by $C e^{-cL^{1/3}}s$. For sufficiently short paths the comparison up to the weaker margins in~\eqref{eq:lamantin-three-stops} applies in both parameters. For more distant endpoints the two absolute increment bounds suffice, as in~\autoref{lem:elephant-buffer}. The projection errors at the initial time satisfy the same difference bound, by the derivative estimate within a box and the size of the errors between boxes. The initial angular coordinate of $p(\sigma)$ has derivative bounded away from zero in $\sigma$. Since the corrected angles agree, we obtain
\begin{equation*}
 |\sigma_2-\sigma_1|\leq C e^{-c L^{1/3}}s,
 \qquad s\leq C|\nu_2-\nu_1|,
\end{equation*}
using $Lu/B_L=O(1)$ in the second inequality.

\vskip.2cm
\noindent{\bf 2.} \emph{The initial transverse component.}
The vector $N$ is the same at the two points. In the first identity of~\eqref{eq:lamantin-slope-normalization}, the omitted leading longitudinal term is $B_L\eta mG(p(\sigma),N)$. Its difference is $O(e^{-c'L^{1/3}}s)$ by the first step, $G(p(\sigma),N)=O(e^{-cL^{1/3}})$ and the choice of $\sigma_0$. The initial projection and scalar constraint errors have the same difference estimate. Before division, the terms of size $O(L^{-1})$ in the proof of~\eqref{eq:lamantin-slope-sign} have differences $O(s/L)$ by their explicit formulas. Since $\mathfrak a(t_0)\asymp1$, subtraction of the two quotients gives
\begin{equation*}
 \mathfrak w_2(t_0)-\mathfrak w_1(t_0)=
 \frac{\kappa\bigl(p_1(\sigma_1)-p_2(\sigma_1)\bigr)}{G(p'(\sigma_1),N)}
 \bigl(\nu_2^{-1}-\nu_1^{-1}\bigr)+O(s/L).
\end{equation*}
The coefficient of the difference of inverses is uniformly positive. This proves~\eqref{eq:lamantin-slope-secant}.
\end{proof}

\paragraph{Counting the possible products of reflections.}
Fix the center and a time interval $2^j\leq 2+v<2^{j+1}$. Only a bounded number of dyadic radial intervals $[D,2D)$ can meet this interval since $\rho^2\asymp2+v$. For a given such $D$ keep $\varphi_D=\varphi$ fixed. The same reflection matrix may be obtained on several disjoint sets of parameters.

\begin{lemma}[Mean number of possible chambers at an exit]\label{lem:lamantin-chamber-number}
Under the comparison hypotheses of Lemma~\ref{lem:lamantin-angular-coordinate}, there are finite sets of matrices $\mathcal U_{j,D}(\varphi)$ containing $U_v$ for every reached exit in the indicated intervals with corrected angle $\varphi$. One can choose these sets independently of $\eta,\nu$ and the noises, with
\bel{eq:lamantin-chamber-number}
 \int \#\mathcal U_{j,D}(\varphi)\,d\varphi
      \lesssim 1+\log(1+j).
\ee
\end{lemma}

\begin{proof}
By the comparison of the unfolded position with the ray in~\eqref{eq:lamantin-common-phase}, the unfolded point is within $C D^{-1}(\log D)^p$ of the ray from $P$ of direction $\varphi$ at a parameter within a fixed distance of $\log(D/L)$. At an exit every height is at least $cD^{1/3}$ by switching and ridge separation. Thus the unit point has hyperbolic distance at least $c'D^{-2/3}$ from each bounding wall, by the distance formula for a spacelike normal. The two points lie in the same open chamber for large $L$. In particular the matrix belongs to the list of chambers met by a segment of that ray of bounded length. A chamber determines the matrix uniquely since the three angles of the fundamental triangle are distinct.

Write $H$ for the largest folded total component along this segment. By the logarithmic ridge bound at the exit, the comparison just proved and the Lipschitz bound on the logarithm of the height, a reached exit requires $H\leq C(1+j)^{\beta/2}$. Above this level take the empty list. Otherwise use all chambers whose interiors meet the segment. There are at most $C(1+H)$ of them by the strip count in the proof of Proposition~\ref{prop:elephant-whole}. The sets are measurable since meeting an open chamber can be tested at rational parameter values on a slightly extended open segment. By~\eqref{eq:cone-occupation} and~\eqref{eq:chamber-cusp-volume} the angular measure of $\{H>h\}$ is at most $C/h$ for $h\geq1$. Integration up to $C(1+j)^{\beta/2}$ proves~\eqref{eq:lamantin-chamber-number}.
\end{proof}

\paragraph{A bound without counting the connected components of a branch.}
The next estimate compares the change of the normalized product with the separation of its initial values. We never divide by the small outgoing coefficient. Take the first small exit $v=r_i$ in~\eqref{eq:lamantin-small-exit} before or at the stop. Use the actual protected coefficient $C^+(v)=C_{A_i}(v,x_*)$. For an exit in the time interval of index $j$ and the radial interval of scale $D$, put
\bel{eq:lamantin-normal-change}
 e(v)=\mathfrak w(v)-\mathfrak w(t_0).
\ee
The same $\varphi_D$ is used in both terms. The estimate~\eqref{eq:lamantin-scale-product} gives, with a uniform $C$,
\bel{eq:lamantin-exit-interval}
 \Bigl|\mathfrak w(t_0)+e(v)+\frac{h(U_vN)}{B_L}\Bigr|
     \leq C\frac{|C^+(v)|}{1+j}.
\ee
Indeed $ST/2=2C^+ Z_i^+$ at the exit, and $|C^+|\gtrsim (1+j)^{-1}$ by protection. The error in~\eqref{eq:lamantin-scale-product} is smaller than $C(1+j)^{-2}$. For this estimate we need the free velocity and frame comparison, with no polylogarithmic upper bound on the outgoing shear or torsion. When the hypotheses of Proposition~\ref{prop:lamantin-signed-output} hold one can instead use $e(v)=\mathcal W(w,v)-\mathfrak w(t_0)$ in~\eqref{eq:lamantin-exit-interval}. Under the weaker assumptions of Lemma~\ref{lem:lamantin-full-source}, we may use the signed sum over all three walls, setting
\bel{eq:lamantin-full-change}
 e(v)=\mathfrak w(w)-\mathfrak w(t_0)
       -\frac{1}{\mathfrak a(w)}
        \sum_{w\leq l_i<r_i\leq v}u_i\chi_i .
\ee
We use the indicated choice of $w$ when it exists and~\eqref{eq:lamantin-normal-change} otherwise. In~\eqref{eq:lamantin-full-change} we may in particular choose a free observation determined by the common ray, as in Lemma~\ref{lem:lamantin-common-word} below. The comparison below applies to any one of these choices made consistently. It concerns values and requires no estimate for a parameter derivative of the discarded error.

Fix the center, noises, $\eta$, $j,D,\varphi_D$ and one matrix $U$ in Lemma~\ref{lem:lamantin-chamber-number}. For a reached history, $\nu$ determines at most one $\theta$ by angular injectivity. Consider the subset on which the selected exit has $U_v=U$. For $\nu_1<\nu_2$ in this subset let $v_1,v_2$ be their respective exits. We will use the one-sided estimate
\bel{eq:lamantin-one-sided-change}
 e(v_2)-e(v_1)
    \leq \bigl(c_2-\lambda_{j,D,U}\bigr)(\nu_2-\nu_1)+r_{j,D,U},
\ee
where $\lambda_{j,D,U}>0$, $r_{j,D,U}\geq0$. The indices on these bounds allow dependence on all the fixed variables. Denote by $b_{j,D,U}$ any common upper bound for $|C^+(v)|$ on this subset. The estimates can also be taken on a larger set of exits, if available. A negative change of $e$ can improve $\lambda_{j,D,U}$. The estimate for the first variation~\eqref{eq:lamantin-polylog-variation} suffices to compare the directions. Here we need to control how much the change in~\eqref{eq:lamantin-full-change} offsets the initial separation~\eqref{eq:lamantin-slope-secant}. Even a uniform positive lower bound for $\lambda_{j,D,U}$ leaves the widths of the exit intervals to be summed.

\begin{proposition}[Probability of small exits from a comparison of two parameters]\label{prop:lamantin-secant-cost}
In dimension $3$, use the prepared law of Proposition~\ref{prop:lamantin-uniform-slope} and the stopped developments on the doubled balls in the billiard-time gauge. Assume the comparison and transfer hypotheses specified at the beginning of Section~\ref{subsec:lamantin-longitudinal}, with measurable first small exits. One may include the height test with the derivative estimates in Proposition~\ref{prop:lamantin-height-test} or Proposition~\ref{prop:lamantin-pair-test}. For any integer $J\geq j_0$ let $\mathcal E_{\rm late}$ be the event of a selected first small exit of index $j\geq J$. Outside an exceptional set of joint probability at most $p_L$ assume~\eqref{eq:lamantin-one-sided-change} with measurable bounds as above. Then one has
\bel{eq:lamantin-secant-cost}
 \mathbb P(\mathcal E_{\rm late})\leq p_L+
 C\sum_{j\geq J}\sum_D
   \int\sum_{U\in\mathcal U_{j,D}(\varphi)}
    \min\Bigl(1,\frac{b_{j,D,U}/(1+j)+r_{j,D,U}}{\lambda_{j,D,U}}\Bigr)
       \,d\varphi\,d\eta\,d\mu_L .
\ee
Here one sums only over the bounded number of radial intervals for index $j$. For an empty subset the corresponding summand is zero. In particular, if for some $\delta_1>0$ the bounds satisfy
\bel{eq:lamantin-secant-sufficient}
 \frac{b_{j,D,U}+(1+j)r_{j,D,U}}{\lambda_{j,D,U}}
   \lesssim (1+\log(1+j))^{-2-\delta_1},
\ee
then $\mathbb P(\mathcal E_{\rm late})\leq p_L+C_{\delta_1}(1+\log(1+J))^{-\delta_1}$.
\end{proposition}

\begin{proof}
Compare any two parameters outside the exceptional set in the specified subset. In~\eqref{eq:lamantin-exit-interval} the term $h(UN)/B_L$ is identical at the two exits, even when the times differ. We shall identify the preceding reflections in Lemma~\ref{lem:lamantin-common-word} below. Subtracting the expressions inside the absolute values, we obtain from~\eqref{eq:lamantin-slope-secant} and~\eqref{eq:lamantin-one-sided-change}
\begin{equation*}
 \lambda_{j,D,U}(\nu_2-\nu_1)
       \leq \frac{2C b_{j,D,U}}{1+j}+r_{j,D,U}.
\end{equation*}
This bounds the diameter of the entire subset, so its length satisfies the same estimate regardless of the number of components. The joint density bound in Proposition~\ref{prop:lamantin-uniform-slope} proves~\eqref{eq:lamantin-secant-cost} by integration. The angular variable can change from one radial interval to another since each contribution is estimated under the original measure. Under~\eqref{eq:lamantin-secant-sufficient}, the bound~\eqref{eq:lamantin-chamber-number} gives the convergent sum
\begin{equation*}
 C\sum_{j\geq J}\frac{1}{(1+j)(1+\log(1+j))^{1+\delta_1}}
 \lesssim_{\delta_1}(1+\log(1+J))^{-\delta_1}.\qedhere
\end{equation*}
\end{proof}

\paragraph{The time interval covered by the original count.}
We use the original count to exclude most early exits before applying Proposition~\ref{prop:lamantin-secant-cost}. We include the cost of excluding earlier histories, since a limit of laws selected on increasing finite intervals would not give the required conclusion for a single law.

\begin{corollary}[Total probability of contact with the stopping levels]\label{cor:lamantin-late-start}
In the setting of Proposition~\ref{prop:lamantin-secant-cost} let $J\coloneqq\lfloor\sqrt{B_L}\rfloor$. The probability of a selected small exit with $j<J$ is $O_\beta(B_L^{-1/2})$. Let $G_j$ denote the sum over $D$ of the integrals in~\eqref{eq:lamantin-secant-cost} at index $j$. For some $\delta_1>0$, assume that~\eqref{eq:lamantin-secant-sufficient} holds or, more generally, that on successive groups of indices one has
\begin{equation*}
 \sum_{K\leq j<2K}G_j\lesssim(1+\log K)^{-1-\delta_1},
 \qquad K=2^hJ,\quad h=0,1,\ldots .
\end{equation*}
Then the probability of any finite first contact in Theorem~\ref{thm:lamantin-three-stops}, including the optional height test, is bounded by
\bel{eq:lamantin-total-late}
 p_L+C\Bigl((\log L)^{1-\beta/2}
       +(1+\log B_L)^{-1/2}
       +(1+\log B_L)^{-\delta_1}+b_L\Bigr).
\ee
The term $b_L$ can be omitted when the height test is not used. If $p_L=o_L(1)$ one obtains the selection of centers and, under the geometric hypotheses of Theorem~\ref{thm:elephant-observers}, the selection of timelike observers.
\end{corollary}

\begin{proof}
We first use the original count and ridge levels of~\eqref{eq:lamantin-stops} on the same initial data, up to $2+t=2^J$. The proof of Theorem~\ref{thm:lamantin-growing} applies for fixed $\nu$, with constants uniform on $[1/2,1]$ as in Proposition~\ref{prop:lamantin-uniform-slope}. Until contact with these original levels all free coefficients have the fixed lower bound~\eqref{eq:lamantin-contact-time} by Corollary~\ref{cor:lamantin-first}. This excludes~\eqref{eq:lamantin-small-exit} for $L$ large. Uniqueness identifies the histories up to their common observation. An original ridge contact would also end the observation under~\eqref{eq:lamantin-three-stops}. This includes a tie, since no small exit occurs at that contact. Hence the original count must have reached its level strictly earlier. As in the distribution estimate~\eqref{eq:26-first-distribution}, the count bound~\eqref{eq:lamantin-count-prob} costs at most $C_\beta J/B_L$. We keep $B_L$ in the test since $B_L/\nu\asymp B_L$, and integrate the joint upper bound in $\nu$ without conditioning on survival. Any additional stop can only shorten the observation.

For $j\geq J$ we apply Proposition~\ref{prop:lamantin-secant-cost}. The pointwise bound gives the stated estimate on each group by~\eqref{eq:lamantin-chamber-number}. In either case we sum the integrals first, using
\begin{equation*}
 \sum_{h\geq0}(1+\log J+h\log 2)^{-1-\delta_1}
 \lesssim_{\delta_1}(1+\log J)^{-\delta_1}.
\end{equation*}
We count the exceptional set only once. The first contact of the coefficient gap requires a small exit by Lemma~\ref{lem:lamantin-last-update} or the argument following that lemma, using~\eqref{eq:three-weighted-W},~\eqref{eq:lamantin-pair-W} or the estimate after the last update~\eqref{eq:last-shear-after}. The ridge and count probabilities follow from Proposition~\ref{prop:lamantin-relaxed} with the other stops in effect. Adding the cost of the height test when present proves~\eqref{eq:lamantin-total-late}. For a fixed $0<\alpha<1$ and $p_L=o_L(1)$ we choose $L$ once so that this upper bound is less than $1-\alpha$. We now apply the selection argument of Theorem~\ref{thm:lamantin-three-stops} with the probability bound~\eqref{eq:lamantin-total-late}. The estimate of Proposition~\ref{prop:lamantin-secant-cost} uses the joint law of the initial parameters directly, so this step requires no differentiation of the exit times.
\end{proof}

\subsection{Comparison along the same sequence of reflections}
\label{subsec:lamantin-common-word}

\paragraph{The order in which the ray crosses the walls.}
We keep the stopped vacuum developments in the billiard-time gauge and the joint law of Section~\ref{subsec:lamantin-longitudinal}. Throughout this subsection we assume the geometric estimates of Lemma~\ref{lem:lamantin-cusp-mass}, including the free switching margins and the estimates on a passage. We compare two first small exits in the same time interval of index $j$ and radial interval $[D,2D)$. Fix the center, the noises, $\eta$, the direction $\varphi_D$ and the final matrix $U$. The times of the two observations need not agree. We index only completed reflections, leaving direct passages in the free evolution. Write $\Delta$ for the second value minus the first, with $\nu_2>\nu_1$. Each $u_i$ below is the signed normal velocity at the center at entry.

\begin{lemma}[Identification of the preceding reflections]\label{lem:lamantin-common-word}
For the two exits just described, one obtains the same ordered list of reflected walls $A_1,\ldots,A_m$. Let $U^{(i)}$ be the common matrix after reflection $i$, with $U^{(0)}$ the identity. If $s_i$ is the parameter at which the ray from $P$ in direction $\omega_D$ crosses the corresponding mirror, put
\bel{eq:lamantin-common-crossings}
 D_i=L e^{s_i},\qquad z_i=U^{(i-1)}(P+\omega_D),\qquad
 \widehat u_i=w_{A_i}\cdot z_i .
\ee
On each history and for every fixed $N_0>0$ one has
\bel{eq:lamantin-common-speeds}
 d_{l_i}\asymp D_i\asymp d_{r_i},\qquad
 u_i=\lambda\widehat u_i+O_{N_0}(D_i^{-N_0}),
\ee
where the factor $\lambda$ of Lemma~\ref{lem:lamantin-cusp-mass} is taken separately on each history. In particular for $j\geq J=\lfloor\sqrt{B_L}\rfloor$ one may take free observations $w$ on the two histories such that
\bel{eq:lamantin-common-index}
 d_w\asymp 2^{j/5},\qquad
 \{i:w\leq l_i<r_i\leq v\}=\{k,\ldots,m\}
\ee
with the same index $k$. The choice $k=m+1$ means that the list after $w$ is empty.
\end{lemma}

\begin{proof}
At every free endpoint in question the distance of the unfolded unit position to each bounding mirror is at least $c d^{-2/3}$ by the switching levels and ridge separation. The error in the common phase estimate~\eqref{eq:lamantin-common-phase} is strictly smaller, uniformly for $d\gtrsim L$. Thus the comparison point on the ray is in the interior of the same chamber. We use the direction of the last radial interval at \emph{every} such point. The parameter $\tau$ increases strictly. At time $t_0$ the point at $\tau(t_0)$ and the point at zero lie in the initial chamber. The segment between them stays there by convexity, even if $\tau(t_0)<0$.

Two successive free endpoints without a turn lie in the same chamber. The two endpoints of a reflection lie in adjacent chambers. The open segment between these last two interior points crosses precisely their common mirror. Indeed no other mirror separates their interiors, and a geodesic through an interior point cannot meet any mirror twice or run along it. A crossing at a vertex would cross another mirror as well. This accounts for every crossing until the terminal point. Both terminal points lie in $U^{-1}\mathcal C$, and the segment between them stays inside that chamber. This proves equality of the ordered lists without continuing any intermediate value of $\nu$.

Since $\tau(l_i)<s_i<\tau(r_i)$, the phase formula and the bound on the relative duration give the two radial comparisons. At entry, the comparison of the unfolded velocity with $\lambda(P+\omega_D)$ in the proof of Lemma~\ref{lem:lamantin-cusp-mass} has an error decreasing faster than any power of $d_{l_i}$. Folding costs only a polynomial by Proposition~\ref{prop:lamantin-chamber}. This proves~\eqref{eq:lamantin-common-speeds}. Finally each exit has $d_v\asymp 2^{j/2}$, while $d_{t_0}\asymp L\leq B_L$. Choose a common parameter in $[\log(2^{j/5}/L),\log(2^{j/5}/L)+1]$ distinct from all crossings. For large $L$ it lies strictly between $\tau(t_0)$ and $\tau(v)$ on both histories. If the corresponding observation is free, take it for $w$. Inside a passage take the free endpoint whose chamber contains the point of the ray at this parameter. Either endpoint works on a direct passage. The relative duration bound preserves the radial comparison. We take $k$ to be one plus the number of crossings preceding the chosen parameter. This also covers a terminal direct passage with no intervening reflection after $w$. Choosing the first admissible rational in a fixed enumeration makes the selection measurable.
\end{proof}

\paragraph{The derivative in the direction of the final field.}
The transfer~\eqref{eq:three-source-terms} uses a different field at different entrances. We can keep the field fixed by going back to the third momentum constraint. At the center of each history, let $X$ have the components of $\ve_3(v)$ in the reference frame. We hold these components constant in time. In particular, at an earlier time $s$ the derivative $X$ usually differs from $\ve_3(s)$. We use the linear form of Section~\ref{sec:three-evolution} and write
\bel{eq:lamantin-final-field}
 \begin{aligned}
 \frac12\mathcal L_s(X)
  &=G(\vb,X\va)(s)-X(3\vbtot+\vb^1-\vb^3)(s),\\
 \mathcal T(v)&=\sum_{a=1,2}(\vb^3-\vb^a)(v)\,\vT^a{}_{a3}(v).
 \end{aligned}
\ee
The subscript on $\mathcal L$ specifies the time of evaluation. Spatial derivatives are taken at fixed times. We first differentiate and then evaluate at the center.

\begin{proposition}[A signed sum of logarithmic derivatives at the three walls]\label{prop:lamantin-final-field}
Consider the histories of Lemma~\ref{lem:lamantin-common-word} with the frame bounds of Lemma~\ref{lem:lamantin-transport-scale}. Assume the free estimates and the endpoint identities of Proposition~\ref{prop:single-wall-endpoints} through one spatial derivative, with rapidly decreasing errors, and polynomial bounds for the fields and their first derivatives. Let $j\geq J$ and use the cut $w$ from~\eqref{eq:lamantin-common-index}. For each history put $G_i=\log|C_i|$ at $l_i$. With the actual change $e$ in~\eqref{eq:lamantin-normal-change}, for every fixed $N_0>0$ one has
\bel{eq:lamantin-signed-secant}
 \begin{aligned}
 \Delta e
 &=\Delta\Bigl(\frac{\mathcal L_w(X)/2+\mathcal T(v)}{\mathfrak a(v)}
                     -\mathfrak w(t_0)\Bigr)\\
 &\quad-\sum_{i=k}^m\widehat u_i\,
             \Delta\Bigl(\frac{\lambda}{\mathfrak a(v)}XG_i\Bigr)
        +O_{N_0}\bigl((1+j)^{-N_0}\bigr).
 \end{aligned}
\ee
In the sum, each coefficient is differentiated at its own entrance. The two normalizations and the two fields are evaluated on their respective histories.
\end{proposition}

The expression includes wall $3$ even though $h(\vb)$ is unchanged by that reflection. It uses no division by the small outgoing coefficient. Unlike the estimate~\eqref{eq:lamantin-signed-output}, this formula retains the terminal torsion and does not require the stronger free bounds of Lemma~\ref{lem:lamantin-summable-algebraic}.

\begin{proof}
\noindent{\bf 1.} \emph{The two endpoints.}
At the free exit $v$, the only unweighted shear product in the third momentum constraint~\eqref{Jdom} is $-ST$. Since $X=\ve_3(v)$ there, subtracting $Xh(\vb)$ from $ST/2$ gives the identity of Section~\ref{sec:three-evolution},
\bel{eq:lamantin-final-boundary}
 \frac{Q(v)}2=\frac{\mathcal L_v(X)}2+\mathcal T(v)
                       +O_{N_0}(d_v^{-N_0}).
\ee
The remaining terms contain a small exponential at a free time. Polynomial factors from differentiating them are harmless. At $w$ we keep $\mathcal L_w(X)$ itself. Replacing it by $\mathcal L_w(\ve_3(w))$ would omit the changes of frame at wall $3$.

\bse
\vskip.2cm
\noindent{\bf 2.} \emph{A single reflection.}
For a quantity evaluated at the two free ends of passage $i$ write $\Delta_i$ for its change along one history. The calculation of the contraction in Step~{\bf 2} of the proof of Proposition~\ref{prop:drop-directions}, also used in~\eqref{eq:three-entry-contraction}, gives
\bel{eq:lamantin-final-contraction}
 \Delta_i G(\vb,X\va)
  =Xu_i-u_i XG_i+O_{N_0}(D_i^{-N_0}).
\ee
Indeed the common reflection preserves the pairing, the flight term contains $G(\vb,X\vb)$ at a free endpoint, and the displacement contributes $-u_i X\log|C_i/u_i|$. We use only this identity, before estimating any sum. The linear form $b\mapsto 3b_{\rm tot}+b^1-b^3$ changes by $u_i$ at each of the three reflections. For wall $1$ the changes of the total, first and third components are $u_i,-u_i,u_i$. At walls $2$ and $3$ the adjacent components are interchanged. Differentiating the reflected velocity at fixed times therefore gives
\bel{eq:lamantin-final-step}
 \frac12\Delta_i\mathcal L(X)=-u_i XG_i+O_{N_0}(D_i^{-N_0}).
\ee
\ese
The two terms $Xu_i$ cancel before any estimate. On the intervening flights and direct passages we integrate the differentiated constraint as in the proof of~\eqref{eq:three-entry-contraction}.

\vskip.2cm
\noindent{\bf 3.} \emph{Subtraction.}
The bound $|C_i|\gtrsim\ell_i^{-1}$ and the polynomial derivative bounds allow us to use~\eqref{eq:lamantin-common-speeds} in~\eqref{eq:lamantin-final-step}. The logarithmic count on dyadic intervals makes the errors summable to every order in $d_w^{-1}$, by starting with a larger order of decay. We sum from $w$ to $v$ and use~\eqref{eq:lamantin-final-boundary}. Division by the actual $\mathfrak a(v)\asymp1$ on each history introduces no error proportional to an intermediate product. We subtract the two identities and then the two initial values to obtain~\eqref{eq:lamantin-signed-secant}. In particular no error depending only on the initial scale $L$ has been discarded.
\end{proof}

\paragraph{The two ends of an alternation.}
For the following pairing we also assume protection of the active coefficient through one spatial derivative in~\eqref{eq:three-transfer-table} and on the adjoining free flight. Consider a maximal string $a,\ldots,b$ of walls $1,2$ in $k,\ldots,m$. The common signed velocities have constant difference $\sigma=z_a^1+z_a^2$ since both reflections preserve this sum. Indeed the consecutive active velocities for a vector $(x,y,z)$ are $2x,y+3x$ in order $1,2$, and $y-x,2y$ in order $2,1$. Put $q_i=\widehat u_i-\sigma/2$ for $a\leq i\leq b$ and $q_{b+1}=\widehat u_b+\sigma/2$. This last value is extrapolated within the alternation. On each history one has
\bel{eq:lamantin-final-pairs}
 \begin{aligned}
 2\sum_{i=a}^b\widehat u_i XG_i
 &=q_a XG_a+q_{b+1}XG_b
   +\sum_{a<i\leq b}q_i\,X\log|ST/4|(l_i)\\
 &\quad+O_{N_0}(D_a^{-N_0}).
 \end{aligned}
\ee
Indeed $2\widehat u_i=q_i+q_{i+1}$. On collecting equal multipliers the interior term is $q_i X(G_{i-1}+G_i)$. The preceding active coefficient is protected up to $l_i$, through one derivative. Its logarithmic derivative can be evaluated there at a rapidly decreasing cost measured at $D_{i-1}$, by the entrance margin and the polynomial bounds there. At $l_i$ the two coefficients are $S/2$ and $T/2$ in one order or the other. The errors sum as in Step~{\bf 3} above. For $a=b$ both endpoint terms are needed and the interior sum is empty.

In~\eqref{eq:lamantin-signed-secant} we take the difference of these expressions with their respective factors $\lambda/\mathfrak a(v)$, keeping the individual terms for wall $3$. Thus the interior of an alternation involves the logarithm of the product. At the ends we still need the logarithms of the individual protected coefficients. The identity gives no estimate for the difference of their spatial derivatives on two histories.

\paragraph{The contribution of the torsion at the exit.}
Under the weaker estimates, we retain the last term $\mathcal T(v)$ in the momentum constraint. Only one derivative contributes to it at leading order. We make its coefficient explicit. For this purpose put $F_i=\ve_2(l_i)$, $E_i=\ve_3(l_i)$ and $\gamma_v=(\vb^3-\vb^2)(v)$. At the indicated entrance we use the field
\bel{eq:lamantin-third-field}
 X_i=X\quad(A_i=1,2),\qquad
 X_i=X-\frac{\gamma_v}{C_i}F_i\quad(A_i=3).
\ee

\begin{proposition}[The logarithms needed at a first small exit]\label{prop:lamantin-log-band}
Under the assumptions of Proposition~\ref{prop:lamantin-final-field}, assume also the transfers~\eqref{eq:upper-transfer} through one derivative of the wall integral, the bounds of Lemma~\ref{lem:three-speed-tail}, the frame estimates of Lemma~\ref{lem:lamantin-transport-scale} and the protection $|C_3|\geq c_0/2$. Suppose the free shear and torsion are bounded by $C(2+t)^{5/6}$ and the initial fields are uniformly bounded in these components. At a first small exit with $j\geq J$, one may use in~\eqref{eq:lamantin-exit-interval} the change
\bel{eq:lamantin-log-band}
 e(v)=\frac{\mathcal L_w(X)}{2\mathfrak a(v)}-\mathfrak w(t_0)
       -\frac{\lambda}{\mathfrak a(v)}
            \sum_{i=k}^m\widehat u_i X_iG_i .
\ee
If in addition the weighted bound~\eqref{eq:three-weighted-first-only} holds, one may use the simpler expression
\bel{eq:lamantin-log-band-weighted}
 e(v)=\mathfrak w(w)-\mathfrak w(t_0)
       -\frac{\lambda}{\mathfrak a(v)}
                \sum_{i=k}^m\widehat u_i XG_i .
\ee
In the last sum one may also replace $X$ by $E_i$ at each entrance.
\end{proposition}

The exponent $1/5$ in~\eqref{eq:lamantin-common-index} ensures both $\ell_{\log}(w)\asymp 1+j$ and $d_w^{5/3}=o(d_v)$. Any fixed exponent strictly between $0$ and $3/10$ would do. With the constant field $X$, the pairing~\eqref{eq:lamantin-final-pairs} remains available for both expressions.

\begin{proof}
\noindent{\bf 1.} \emph{The component changed by a derivative at wall $3$.}
In the two components $\vT^a{}_{a3}$, $a=1,2$, the operator~\eqref{eq:spatial-impulse-operator} has only one nonzero entry. It adds $F_i I_i$ to $\vT^2{}_{23}$ at wall $3$. At that wall the completed integral is $-u_i/C_i$ up to rapidly decreasing errors through one derivative, so
\bse
\bel{eq:lamantin-log-band-transfer}
 F_i I_i=-\frac{F_i u_i}{C_i}+\frac{u_i}{C_i}F_i G_i
              +O_{N_0}(D_i^{-N_0}).
\ee
At all three walls the algebraic change of these components is bounded by $C\ell_i U_i(1+d_{l_i}^{5/3})$ by the polynomial transfer~\eqref{eq:upper-transfer}, since $|I_i|\lesssim\ell_i U_i=o_L(1)$. The free velocity comparison in Lemma~\ref{lem:lamantin-transport-scale} gives $|F_i u_i|\lesssim (1+\log D_i)^p$. Indeed each unfolded derivative in~\eqref{eq:lamantin-fixed-transport} has bounded components along the null direction and its unit normal after resolution as in Step~{\bf 3} of that proof. The folded normal costs at most a power of the logarithm.

Summing from $w$ and using $U_i\lesssim D_i^{-1}(1+\log D_i)^p$, the logarithmic count and $|\vb(v)|\lesssim d_v^{-1}(1+j)^p$, we obtain
\bel{eq:lamantin-terminal-torsion}
 \mathcal T(v)=\gamma_v\sum_{\substack{k\leq i\leq m\\A_i=3}}
                 \frac{u_i}{C_i}F_i G_i
     +O\Bigl(\frac{1+d_w^{5/3}+d_v^{2/3}}{d_v}(1+j)^p\Bigr).
\ee
\ese
The remainder decreases exponentially in $j$. Replacing $u_i$ by $\lambda\widehat u_i$ costs a rapidly decreasing error. In the expression for $Q(v)/2$ this contribution has the opposite sign to the sum of $\lambda\widehat u_i XG_i$. This gives the field~\eqref{eq:lamantin-third-field} and proves~\eqref{eq:lamantin-log-band}, since the discarded error is smaller than $(1+j)^{-2}\lesssim |C^+(v)|/(1+j)$.

\vskip.2cm
\noindent{\bf 2.} \emph{The gain from the weighted sum.}
Write $R_L=o_L(1)$ for a uniform bound on the sum in~\eqref{eq:three-weighted-first-only}. For $s=w,v$ and $l_i\leq s$ at a completed reflection, Step~{\bf 1} of Lemma~\ref{lem:three-speed-tail} and the free estimates give
\bse
\bel{eq:lamantin-past-weight}
 |\vb(s)|\lesssim\min\bigl(\mathfrak b_i,d_s^{-1}(1+\log d_s)^p\bigr),
 \qquad \mathfrak b_i\gtrsim d_{l_i}^{-2}.
\ee
The first bound uses the decrease of $-G(\barrew,\vb)$ through earlier reflections, including the last completed one up to a rapidly decreasing error. The same upper bound holds for $|\ve_3(v)-\ve_3(s)|$ in the reference frame. Indeed only wall $3$ changes this field to leading order, with cost $C U_h$ at reflection $h$ since $C_3$ is protected. The unweighted sum of the later $U_h$ is at most $C\mathfrak b_i$ by that same step, and the logarithmic count gives the second bound by summing from $s$ onwards.

For $d_{l_i}\geq d_s^{1/4}$ we have $\ell_i\gtrsim1+j$. For the earlier indices the ratio of $d_s^{-1}(1+\log d_s)^p$ to $\mathfrak b_i$ is at most $C d_s^{-1/2}(1+\log d_s)^p$. Thus for $s=w,v$ we have
\bel{eq:lamantin-boundary-weight}
 \bigl(|\vb(s)|+|X-\ve_3(s)|\bigr)
   \sum_{r_i\leq s} U_i\Lambda_{i,1}
       \lesssim R_L(1+j)^{-2}.
\ee
\ese
The same argument as for~\eqref{eq:lamantin-terminal-torsion}, now starting at $t_0$ with bounded torsion, proves $|\mathcal T(s)|=o_L(1)(1+j)^{-2}$ at both observations. For this we use $|F_iG_i|\lesssim\Lambda_{i,1}$ and $|C_i|\geq c_0/2$ at wall $3$.

\vskip.2cm
\noindent{\bf 3.} \emph{The earlier endpoint and the field in the sum.}
For a unit reference field $Y$, summing~\eqref{eq:lamantin-final-step} from $t_0$ bounds $|\mathcal L_w(Y)|$ by $C(1+\sum_{r_i\leq w} U_i\Lambda_{i,1})$. The initial term is bounded by the preparation, and the summable errors here only have to be bounded. By~\eqref{eq:lamantin-boundary-weight} we may therefore replace $\mathcal L_w(X)/2$ by $Q(w)/2$ with error $o_L(1)(1+j)^{-2}$. The change from $\mathfrak a(v)$ to $\mathfrak a(w)$ in this term costs as little. Indeed, by~\eqref{eq:lamantin-fixed-transport} and the bounds on the horizontal derivatives in the same proof,
\begin{equation*}
 |\mathfrak a(v)-\mathfrak a(w)|
 \lesssim |X-\ve_3(w)|+B_L e^{-c d_w^{1/3}} .
\end{equation*}
Here $B_L e^{-cL^{1/3}}$ is bounded, and $d_w\asymp2^{j/5}$ dominates every power of $1+j$. The bound for $\mathcal L_w(Y)$ grows at most polynomially in $d_w$ by the lower bound on $\mathfrak b_i$ in~\eqref{eq:lamantin-past-weight}. Applying~\eqref{eq:lamantin-boundary-weight} again proves~\eqref{eq:lamantin-log-band-weighted}. Finally we replace $\lambda\widehat u_i$ by $u_i$ at total cost $O_{N_0}((1+j)^{-N_0})$ by~\eqref{eq:lamantin-common-speeds} and the polynomial derivative bounds. Since $|X-E_i|\lesssim\mathfrak b_i$ by the same tail estimate, we obtain
\begin{equation*}
 \sum_{i=k}^m |u_i|\,|(X-E_i)G_i|
    \lesssim\sum_{i=k}^m\mathfrak b_i U_i\Lambda_{i,1}
    \lesssim R_L(1+j)^{-2}.\qedhere
\end{equation*}
\end{proof}

\paragraph{A common lower bound for the mass before an exit.}
In the notation of~\autoref{subsec:ratio-across} let $j_{\rm in}=\lfloor\log_2(2+t_0)\rfloor$ and let $W_{j-j_{\rm in}}$ be the accumulated mass $W(2^j,v)$ of~\eqref{eq:lamantin-relaxed}. It is fixed throughout the time interval of index $j$. For a comparison of two parameters, we need a lower bound valid simultaneously on all reached histories at the same corrected angle. We also need to count the chambers at this angle. We do both before restricting the angular measure to the reached set.

\begin{lemma}[Counting the chambers with the mass of earlier excursions]\label{lem:lamantin-weighted-list}
Assume the phase and switching estimates of Lemma~\ref{lem:lamantin-common-word}, the lower estimate for the mass~\eqref{eq:lamantin-growth-lower} and the logarithmic ridge bound of Lemma~\ref{lem:lamantin-chamber-number}. For every $j\geq J$ and each possible $D$ there is a measurable function $V_j(\varphi)\geq B_L$ such that at every reached exit in these intervals with corrected angle $\varphi$, one has
\bel{eq:lamantin-common-mass}
 W_{j-j_{\rm in}}\gtrsim V_j(\varphi).
\ee
For each $p>0$, the lists of Lemma~\ref{lem:lamantin-chamber-number} satisfy
\bel{eq:lamantin-weighted-list}
 \int \#\mathcal U_{j,D}(\varphi)\,V_j(\varphi)^{-p}\,d\varphi
       \lesssim_p \frac{1+\log(1+j)}{(B_L+j)^p}.
\ee
The bounds are uniform over the chosen centers.
\end{lemma}

\begin{proof}
\noindent{\bf 1.} \emph{The earlier digits.}
Use normalized angular measure on the entire circle at $P$ and write $\xi=m_0+[0;a_1,a_2,\ldots]$ for the forward endpoint. We may set $V_j=B_L$ on the null set of exceptional endpoints with no infinite expansion. Put $N=\lfloor b j\rfloor$ for a sufficiently small fixed $b>0$. We group directions according to $m_0,a_1,\ldots,a_N$. Retain the groups satisfying
\bel{eq:lamantin-prefix-time}
 C_0+\log(1+m_0^2)+2\sum_{i=1}^N\log(1+a_i)\leq j(\log 2)/10
\ee
for a sufficiently large fixed $C_0$. As in Step~{\bf 2} of Lemma~\ref{lem:26-mass-tail}, the omitted directions have measure at most $C e^{-cj}$. Indeed the first logarithm has an exponential tail, and the conditional moments of $(1+a_i)^{1/2}$ are uniformly bounded by~\eqref{eq:lamantin-digit-tail} and the angular density. Iteration and Markov's inequality give the bound for small $b$.

Set $V_j=\max(B_L,a_1,\ldots,a_N)$ on the retained groups and $V_j=B_L$ elsewhere. Since $j_{\rm in}=O(1+\log L)=o(J)$, the start of the exit interval is at phase $(j-j_{\rm in})(\log 2)/2+O(1)$. By~\eqref{eq:lamantin-time-peak} and~\eqref{eq:lamantin-prefix-time}, every digit larger than $B_L$ in the retained list produces a high peak after the initial interval and before the exit interval, with room for a full earlier dyadic interval containing that peak. We use the direction at the exit also for this comparison. At the peak the lower estimate~\eqref{eq:lamantin-growth-lower} bounds the corresponding $M_B^{\rm int}$ from below by a constant times the digit. This proves~\eqref{eq:lamantin-common-mass} for all the histories in question, including an exit at a stopping time.

\vskip.2cm
\noindent{\bf 2.} \emph{The later height with the earlier digits fixed.}
We show that on each retained group the conditional mean of the number of chambers is $O(1+\log(1+j))$. In the chart for digit $N+1$ of Lemma~\ref{lem:lamantin-height}, the starting point $x_0+ih_0$ is fixed on the group. The forward endpoint $r=[a_{N+1};a_{N+2},\ldots]$ has conditional density at most $C\,dr/r^2$ on $r\geq1$. This follows from the inverse branch derivative in the proof of~\eqref{eq:lamantin-digit-tail} with variable $1/r$, since the angular density varies by a bounded factor on $[m_0,m_0+1]$.

Write $q_N$ for the denominator of the last convergent. The chart estimates give $x_0=-q_{N-1}/q_N+O(q_N^{-2})$ and $h_0\asymp(q_N^2(1+m_0^2))^{-1}$. Thus $d=r-x_0\geq1/2$ for large $L$. At the common parameter $\tau_0=\log(1/h_0)$ the point on this ray is
\bel{eq:lamantin-prefix-position}
 x_0+\frac{d(1-h_0^2)}{d^2+1}
       +\mathrm i\,\frac{d^2+h_0^2}{d^2+1}.
\ee
Indeed $z\mapsto-1/(z-r)$ sends the ray to a vertical line, on which the height is multiplied by $e^{\tau_0}$. In particular the displayed points stay in a fixed compact subset of the half-plane. By~\eqref{eq:lamantin-prefix-time} the parameter $\tau_0$ precedes the entire segment used in Lemma~\ref{lem:lamantin-chamber-number}.

From this time onwards we compare with the ray towards $r$ at elapsed time $\tau-\tau_0$, starting at the original coordinates of $P$ in the half-plane. This comparison point is independent of the digit group. The distance stays bounded, since after the same change of variables the two vertical rays rise by the same factor. The continued fraction charts preserve the tessellation, folding is $1$-Lipschitz and the logarithm of the folded total component is $1$-Lipschitz. Thus the two folded heights are comparable. The density $C\,dr/r^2$ is bounded by a constant times angular measure at $P$. The occupation estimate~\eqref{eq:cone-occupation} and cusp volume~\eqref{eq:chamber-cusp-volume} now give a conditional probability at most $C/h$ for a maximum height above $h\geq1$ on this segment. Its elapsed time interval is fixed on the group. Truncation at the ridge level $C(1+j)^{\beta/2}$ as in Lemma~\ref{lem:lamantin-chamber-number} proves the claimed conditional mean.

\vskip.2cm
\noindent{\bf 3.} \emph{Integration over the earlier digits.}
The lower conditional estimate in~\eqref{eq:lamantin-digit-tail} gives
$\mathbb P(\max_{i\leq N}a_i\leq u)\leq C e^{-cj/u}$ for $u\geq1$. Here $\mathbb P$ denotes normalized angular measure on the full circle. For the retained groups the integral of $V_j^{-p}$ is bounded by
\begin{equation*}
 C_p\int_{B_L}^\infty u^{-p-1}e^{-cj/u}\,du
       \lesssim_p (B_L+j)^{-p}.
\end{equation*}
We multiply by the conditional mean estimate, since $V_j$ is fixed on each group. On the omitted groups the cost is at most $C B_L^{-p}(1+j)^{\beta/2}e^{-cj}$ by the deterministic size of the list. This proves~\eqref{eq:lamantin-weighted-list} without any independence assumption.
\end{proof}

\paragraph{An estimate allowing exceptions in the comparison.}
We return to the initial joint law of Proposition~\ref{prop:lamantin-uniform-slope}. Outside a single measurable set of probability at most $p_L$, let $E\subset[1/2,1]$ be the set of parameters $\nu$ giving a first small exit for the fixed variables $j,D,\varphi,\eta$, center, noises and chamber $U$. For any two of them with $\nu_1<\nu_2$, the common chamber term in~\eqref{eq:lamantin-exit-interval} cancels. Denote by $C_*$ a uniform constant in that estimate. On the pairs to be retained we seek numbers $\lambda_*>0$ and $r_*\geq0$, allowed to depend on the pair, such that
\bse
\bel{eq:lamantin-pair-separation}
 \Delta e\leq(c_2-\lambda_*)(\nu_2-\nu_1)+r_* ,
\ee
\bel{eq:lamantin-pair-width}
 \frac{C_*(|C^+(v_1)|+|C^+(v_2)|)/(1+j)+r_*}{\lambda_*}
 \leq \frac{A}{(1+j)^a}
     \min\bigl(W_{j-j_{\rm in}}^{(1)},W_{j-j_{\rm in}}^{(2)}\bigr)^{-p}.
\ee
\ese
Here $A$ is uniform, $a\geq0$ and $p>0$. The gain can come from the separation or from the sizes of the two protected coefficients. The same choice of expression for $e$ is used on both histories. Write $F\subset\{(\nu_1,\nu_2)\in E^2:\nu_1<\nu_2\}$ for the exceptional pairs and, for $K=2^hJ$, put
\bel{eq:lamantin-pair-area}
 \mathcal F_K=\sum_{K\leq j<2K}\sum_D
   \int\sum_{U\in\mathcal U_{j,D}(\varphi)}
       |F|\,d\varphi\,d\eta\,d\mu_L .
\ee
The area $|F|$ is Lebesgue area in the plane of the two parameters. We do not sample two independent developments.

\begin{theorem}[Selection from a comparison on pairs of initial data]\label{thm:lamantin-pair-selection}
In dimension $3$, take the prepared vacuum law of Proposition~\ref{prop:lamantin-uniform-slope} with $1<s_{\rm seed}<s<2$ and $\beta>2$. Use the billiard-time gauge and the doubled balls~\eqref{eq:elephant-radius}. Assume the stopped comparison, continuation and detection hypotheses of Section~\ref{subsec:lamantin-longitudinal}, including the weaker tests~\eqref{eq:lamantin-three-stops} on the comparison paths, and the geometric hypotheses of Lemma~\ref{lem:lamantin-common-word}. Use the lower mass and ridge estimates of Lemma~\ref{lem:lamantin-weighted-list}. If the height test is used, take $b_L$ from~\eqref{eq:lamantin-height-weight-choice}. Assume joint measurability of the reached exit sets and the exceptional sets in the angular variables and all remaining parameters. Let $\mathcal E_{\rm late}$ denote a first small exit of index $j\geq J=\lfloor\sqrt{B_L}\rfloor$ before or at the stop. If~\eqref{eq:lamantin-pair-separation}--\eqref{eq:lamantin-pair-width} hold outside these sets, then one has
\bel{eq:lamantin-pair-probability}
 \mathbb P(\mathcal E_{\rm late})\leq p_L
  +C\sum_{K=2^hJ,\,h\geq0}\Bigl(
    \frac{K^{1-a}(1+\log K)}{(B_L+K)^p}
       +\sqrt{K(1+\log K)\mathcal F_K}\Bigr).
\ee
In particular, suppose $p_L=o_L(1)$, $a+p>1$ and, for some $\delta>0$,
\bel{eq:lamantin-pair-exceptions}
 \mathcal F_K\lesssim\frac{1}{K(1+\log K)^{3+2\delta}} .
\ee
Then for each $0<\alpha<1$ and all sufficiently large $L$ one obtains the selection of centers in Theorem~\ref{thm:lamantin-three-stops}. Under the geometric hypotheses of Theorem~\ref{thm:elephant-observers} one also obtains its conclusion for timelike observers.
\end{theorem}

For $a=1$ any positive $p$ suffices. For $a=0$ the required power is $p>1$. These exponents concern the width of the set of parameters, independently of the exponents in the derivative estimates at entry.

\begin{proof}
\noindent{\bf 1.} \emph{Length of the set of parameters.}
For a pair outside $F$, subtract the two bounds~\eqref{eq:lamantin-exit-interval} using the initial separation~\eqref{eq:lamantin-slope-secant}. By~\eqref{eq:lamantin-pair-separation} the term $\lambda_*(\nu_2-\nu_1)$ is at most the numerator on the left of~\eqref{eq:lamantin-pair-width}. Thus~\eqref{eq:lamantin-common-mass} gives $\nu_2-\nu_1\leq d$ with $d=C A(1+j)^{-a}V_j(\varphi)^{-p}$. This last bound on the separation of two parameters can also be used directly.

For each $\nu_1\in E$ the interval $(\nu_1,\nu_1+d]$ contains at most length $d$ of $E$. Integrating the length of the remaining upper portion gives
\bel{eq:lamantin-length-area}
 |F|\geq\int_E \bigl(|E\cap(\nu_1,1]|-d\bigr)_+\,d\nu_1
       =\frac12(|E|-d)_+^2 .
\ee
The equality follows by integrating the absolutely continuous tail function whose derivative is $-\mathbf 1_E$. Thus $|E|\leq d+\sqrt{2|F|}$ even if $E$ has many components.

\vskip.2cm
\noindent{\bf 2.} \emph{Summation under the initial law.}
Integrate this length against the density bound after integration in $\nu$, namely $C\,d\varphi\,d\eta\,d\mu_L$, from Proposition~\ref{prop:lamantin-uniform-slope}. Each $j$ has a bounded number of possible radial intervals. The contribution of $d$ on $K\leq j<2K$ is bounded by the first summand in~\eqref{eq:lamantin-pair-probability} by Lemma~\ref{lem:lamantin-weighted-list}. For the other term, Cauchy's inequality and~\eqref{eq:lamantin-chamber-number} give the second summand. We count the original exceptional set of probability $p_L$ only once.

\vskip.2cm
\noindent{\bf 3.} \emph{All times for the same law.}
If $a+p>1$, the first sum is bounded by $C_{a,p}J^{1-a-p}(1+\log J)$. For $a=1$, splitting at $K=B_L$ improves this to $C_p B_L^{-p}(1+\log B_L)^2$. Under~\eqref{eq:lamantin-pair-exceptions}, the second sum costs at most $C_\delta(1+\log J)^{-\delta}$. Both tend to zero. The earlier exits cost $O_\beta(B_L^{-1/2})$ by the first part of Corollary~\ref{cor:lamantin-late-start}. Adding the ridge and count probabilities and, when needed, the height probability as in that corollary gives a total tending to zero. Choosing $L$ once for the prescribed $\alpha$ proves both conclusions.
\end{proof}

\paragraph{An integral estimate for the loss of separation.}
We retain the stopped comparison, detection, geometry and measurability assumptions of Theorem~\ref{thm:lamantin-pair-selection}, without assuming~\eqref{eq:lamantin-pair-separation}--\eqref{eq:lamantin-pair-width}. We use the same sets $E$ and the actual change~\eqref{eq:lamantin-normal-change}. Choose a positive measurable $\lambda_E$ fixed on each such set. Write $\int_K$ for the sum and integral in~\eqref{eq:lamantin-pair-area} acting on the indicated integrand in place of $|F|$. With $p>0$, set
\bse
\bel{eq:lamantin-integrated-width}
 I_{K,p}=\int_K \frac{V_j^p}{\lambda_E}
               \int_E |C^+(v)|\,d\nu ,
\ee
\bel{eq:lamantin-integrated-defect}
 J_{K,2p}=\int_K \frac{V_j^{2p}}{\lambda_E}
     \int_{\nu_1<\nu_2,\ \nu_1,\nu_2\in E}
       \bigl[\Delta e-(c_2-\lambda_E)(\nu_2-\nu_1)\bigr]_+
       \,d\nu_1\,d\nu_2 .
\ee
\ese
We take the positive part after subtracting the signed changes. This includes changes at wall $3$.

\begin{corollary}[A sufficient integral estimate for late exits]\label{cor:lamantin-integrated-pairs}
With the preceding hypotheses and $\ell_K=1+\log K$, one has
\bel{eq:lamantin-integrated-late}
 \mathbb P(\mathcal E_{\rm late})\leq p_L+
 C_p\sum_{K=2^hJ,\,h\geq0}
 \Bigl[\Bigl(\frac{\ell_K I_{K,p}}{(B_L+K)^p}\Bigr)^{1/2}
 +\Bigl(\frac{K\ell_K}{(B_L+K)^p}\Bigr)^{2/3}J_{K,2p}^{1/3}\Bigr].
\ee
In particular $I_{K,p}\lesssim1$, $J_{K,2p}\lesssim K^{-2}$ for the same choice of $\lambda_E$ and $p_L=o_L(1)$ suffice for the selection in Theorem~\ref{thm:lamantin-pair-selection}.
\end{corollary}

\begin{proof}
Denote the two inner integrals divided by $\lambda_E$ by $I_E,J_E$ and put $m=|E|$. The integral of $\nu_2-\nu_1$ on the ordered pairs of $E$ is at least $m^3/6$. Indeed one can replace the distance by the length of $E$ between the two points and count ordered triples. Subtract the two exit inequalities~\eqref{eq:lamantin-exit-interval} using~\eqref{eq:lamantin-slope-secant}, divide by $\lambda_E$ and integrate. We obtain
\begin{equation*}
 m^3/6\leq C m I_E/K+J_E,\qquad
 m\lesssim (I_E/K)^{1/2}+J_E^{1/3}.
\end{equation*}
By~\eqref{eq:lamantin-weighted-list}, $\int_K V_j^{-p}\lesssim_p K\ell_K/(B_L+K)^p$. Apply H\"older's inequality with exponents $2,2$ to the first term and $3,3/2$ to the second. The density bound used in Theorem~\ref{thm:lamantin-pair-selection} gives~\eqref{eq:lamantin-integrated-late}. Under the indicated bounds the two sums tend to zero by dyadic summation of $\ell_K^{1/2}K^{-p/2}$ and $\ell_K^{2/3}K^{-2p/3}$ starting at $J$. The earlier exits and the other stopping events are estimated as in that theorem.
\end{proof}

Increasing $\lambda_E$ can decrease the first integral arbitrarily on a fixed bounded set of exits. For a fixed $E$ the integrand of $J_E$, including the division by $\lambda_E$, then tends pointwise to $\nu_2-\nu_1$. Its integral has lower limit at least $m^3/6$ by Fatou's lemma. Thus this choice alone gives no control of the second integral.

\paragraph{Scope of the selection result.}
The geometric comparison determines which signed sums must be subtracted. It supplies neither a bound on the change of their logarithmic derivatives with $\nu$ nor a lower bound for the separation after these changes. Theorem~\ref{thm:lamantin-pair-selection} quantifies the remaining estimate. The continuation assumptions must also hold along the comparison paths for the same initial law. The selection on growing finite intervals in Theorem~\ref{thm:lamantin-growing} does not require these additional estimates.

\subsection{Infinite histories and the Hausdorff dimension of the set of observers}
\label{subsec:lamantin-infinite-dimension}

We now keep the original two tests~\eqref{eq:lamantin-stops}. A long excursion may violate the count during its ascent, before it can contribute its full mass to the denominator. We prescribe a few peaks in each block of continued fraction digits to provide enough mass for the \emph{next} block. We also exclude close approaches to the finite vertices. We do this for spatial centers of one fixed vacuum datum.

\begin{theorem}[Centers and timelike observers on an infinite interval]\label{thm:lamantin-infinite-dimension}
In spatial dimension $3$, let $1<s_{\rm seed}<s<2$ and $\beta>2$. Use the initial preparation of Proposition~\ref{prop:lamantin-direction} with $B_L=L$, the logarithmic rates of~\eqref{eq:single-ridge-law}--\eqref{eq:common-switching}, the standard wall rate and the doubled balls of~\eqref{eq:elephant-radius} in the billiard-time gauge. One can choose the initial rectangle, a closed coordinate box $K$ with nonempty interior in the initial region and, for every sufficiently large fixed $L$, one original conditioned Gaussian law so that with positive probability its projected vacuum datum has the following properties.
\begin{itemize}
\item The set $E$ of centers in $K$ reaching neither level in~\eqref{eq:lamantin-stops} at any finite time has Hausdorff dimension $3$ and zero reference volume. At every such center one has a pointed $s$-Gevrey rolling development for all $t\geq t_0$. These developments agree on overlaps.
\item In the initial unit timelike phase space one obtains a Borel set of Hausdorff dimension $6$ and zero Liouville volume. Each of its geodesics admits a rolling observer tube for all $t\geq t_0$ and has limiting position in $E$. Its proper time is finite, its Kretschmann scalar is unbounded and it experiences infinitely many gravitational bounces.
\end{itemize}
One computes dimensions in smooth local coordinates.
\end{theorem}

The probability in this theorem refers to the datum. The null sets refer to the original two tests for that datum. Contact with either level is compatible with continued regular evolution.

\begin{proof}
\noindent{\bf 1.} \emph{A parameter on each vertical segment of centers.}
Fix the parameters and noise of one realization in the preparation of Proposition~\ref{prop:lamantin-direction}. We keep the same datum throughout. Write $y=(y',u)$ with $u=y^3$. For fixed $y'$ we use the real endpoint $\xi$ on the boundary of the upper half-plane of Lemma~\ref{lem:lamantin-height}. The endpoint is that of the ray from $P_y$ in the corrected direction, so the null line is $[P_y+\omega]$. This identifies directions based at different points without identifying their tangent circles.

Initially the endpoint is the coordinate of $[p(\theta+u)]$ up to an arbitrarily small $C^1$ error, by~\eqref{eq:elephant-seed}, the small root and the approximation in Proposition~\ref{prop:lamantin-direction}. Indeed the leading velocity has size comparable to $L^{-1}$ and the projection errors can be made exponentially small through one spatial derivative. Choose a compact regular arc away from the pole, and a box on which the endpoint derivative has constant sign and modulus at least $2c_0>0$. The reference point $P_y$ is the normalization of $(1+\kappa u,2-\kappa u,3)$, so $\|\partial_u P_y\|\leq C|\kappa|$. We choose $|\kappa|>0$ sufficiently small with the sign in~\eqref{eq:elephant-momentum}. The constant $c_0$ can be kept fixed in this choice. We then fix the coefficient margins and $\epsilon$ as in Proposition~\ref{prop:lamantin-concentration}. Shrinking the rectangle of parameters, we obtain a common open subinterval of the endpoint images with a fixed positive margin at both ends.

For each completed radial shell let $b_D$ be the increment of the endpoint coordinate between its two ends, starting at $t_0$ in the first shell. Its domain consists only of centers reaching the upper radius by $t_*$. On this possibly disconnected domain we claim that
\bel{eq:lamantin-center-increments}
 \|b_D\|_\infty+\operatorname{Lip}_u b_D\leq C\exp(-cD^{1/3}).
\ee
Here the Lipschitz constant includes pairs in distinct components. We give the details since the center is now the variable and the datum is fixed.

Locally on any finite regular slab, changing the center amounts to evaluating the same fields at a different point. Indeed uniqueness in the common domain of dependence identifies the solutions on overlapping tubes, since the speed is at most $2\ell$ and $-(2r)'=6\ell$. For a fixed finite slab the minimum radius is positive. One can thus compare sufficiently close centers locally throughout the slab. The derivative at fixed time is the spatial coordinate derivative. In passing from one such neighborhood to the next we use the weaker levels $3\fsub/2,2\epsilon$ of Proposition~\ref{prop:lamantin-concentration}. The continuation argument in Step~{\bf 1} there applies at every intermediate center with these margins.

In detail, through radius $2D$ the derivatives of the integrals in~\eqref{eq:lamantin-integrals} cost only a polynomial in $D$, by the spatial bounds and the lower bound on $\mu_A$ on the support. The same holds for the two gaps at interpolated radii, since $\partial_t d^2=2Y\gtrsim1$. At equal time the possible changes of the maximizing index in~\eqref{eq:lamantin-stop-count} preserve this Lipschitz estimate. The distance from the weaker levels on a stronger history is bounded below by a positive constant. Thus a segment of length at most $\exp(-c_1D^{1/3})$ from a stronger center stays within the weaker margins through this shell. To see this, integrate the local bounds up to the first possible loss on the segment. The total change is smaller than the gap, and finite continuation with these strict margins extends the comparison. This is the argument of Lemma~\ref{lem:elephant-buffer}. More explicitly, subdivide into steps shorter than $r(CD^2)/2$, with $CD^2$ an upper bound for the observation times. Use the same interpolation fraction between the initial squared radius and $(2D)^2$ at both centers. Compare first at the earlier time and use $2Y\gtrsim1$ for the remaining time difference. Up to the first possible contact of a neighbor both solutions are available for this comparison. The costs sum with the lengths of the steps, irrespective of their number.

Step~{\bf 3} of Proposition~\ref{prop:lamantin-concentration} applies with one spatial derivative. In particular at a turn both branches use the expression~\eqref{eq:unfolded-incoming} with the preceding matrix. The smooth endpoint coordinate depends also on $P_y$, whose derivative is bounded. Its time derivative and the spatial derivative of that time derivative are $O(\exp(-c_2D^{1/3}))$, after absorbing polynomial factors. Differentiating the increment adds two terms at moving radii of the same order. For larger separations use twice the absolute bound for the increment divided by $\exp(-c_1D^{1/3})$, choosing $0<c_1<c_2$. This proves~\eqref{eq:lamantin-center-increments}.

Extend each increment continuously to the closure of its domain and linearly on complementary intervals, using constants beyond the extreme points and zero for an empty domain. These extensions preserve both bounds. Adding them all to the initial coordinate gives a function $\xi(u)$ on the whole segment with
\bel{eq:lamantin-center-endpoint}
 c_0|u-\tilde u|\leq|\xi(u)-\xi(\tilde u)|\leq C|u-\tilde u|.
\ee
The sum of the bounds in~\eqref{eq:lamantin-center-increments} is $o_L(1)$, so the common image still contains a fixed closed continued fraction cylinder $I$ in the interior of a single integer interval. We take $I$ small enough to stay in the coordinate chart.

If a center reaches an observation in $[D,2D)$ by $t_*$, its endpoint at entry into that shell differs from $\xi(u)$ by at most $C\exp(-cD^{1/3})$. Consequently we may use the ray ending at $\xi(u)$ in Lemma~\ref{lem:lamantin-cusp-mass} for the whole history up to this observation. Indeed replacing $P+\omega_D$ by the new null vector normalized at $P_y$ costs this error times a polynomial in $D$ in the unfolded comparison, including in $Y_f$. With the new $Y_f$ the same phase $\log(d\lambda/Y_f)$ and the same estimates~\eqref{eq:lamantin-common-phase}--\eqref{eq:lamantin-growth-lower} apply. This comparison uses no development after the observation.

\vskip.2cm
\noindent{\bf 2.} \emph{Choosing the digits.}
Keep the prefix defining $I$. After this prefix take consecutive blocks of $\lceil R\rceil$ digits, for $R=L,2L,4L,\ldots$. Choose a small $\delta>0$ and then a large integer $m_*$, both independent of $L$. In each block require
\bel{eq:lamantin-digit-blocks}
 a_i\leq\delta\min\{R,(\log L+i)^{\beta/2}\},
 \qquad
 \delta R/2\leq a_i\leq\delta R
       \quad\text{at least }m_*\text{ times in its second half}.
\ee
The positions of these digits may vary from one sequence to another. We use the absolute index $i$ of the digit. In the second half $i\geq R/2$, so the second requirement is consistent for $L$ large.

We first verify that the count cannot be the first contact for these directions. Apply the comparison just proved at a hypothetical first contact. On any reached time interval $I_B$ outside the high visits the count is bounded. The initial chart and the fixed prefix give bounded counts as well. If a high visit corresponds to digit $i$ of the block $R$, Lemma~\ref{lem:lamantin-height} and~\eqref{eq:lamantin-growth-upper} give $N_B\leq C(1+a_i)$ since $h^2/A\leq A$. For $R=L$ the denominator in~\eqref{eq:lamantin-stop-count} is at least $R$. For $R>L$ each of the $m_*$ selected digits of the preceding block gives a peak of height at least $c\delta R$. These peaks lie in distinct full time intervals before $I_B$. Indeed the visits above height one are disjoint and ordered, and each such peak is at phase distance at least $\log(c\delta R)$ from the ends of its visit, since $|(\log h)'|\leq1$. The initial point has bounded height in every chart, and a full dyadic time interval has bounded phase length. Thus even a visit observed only on its ascent has all the required earlier intervals. By~\eqref{eq:lamantin-growth-lower} each of these contributes $M_{B'}^{\rm int}\geq c'\delta R$. We obtain
\begin{equation*}
 \sqrt{L^2+\mathcal V^{\rm int}(B,t)}\geq c'\delta\sqrt{m_*}\,R\geq R .
\end{equation*}
Here we first choose $\delta$ so that $C(1+\delta R)<\epsilon R$ for $L$ sufficiently large and then take $c'\delta\sqrt{m_*}\geq1$. This excludes contact, also on the last incomplete interval.

The same digit bound excludes ridge contact high in the cusp. For a folded unit point $q$ at large height $h$, $m(q)/q_{\rm tot}\asymp h^{-2}$ by~\eqref{eq:triangle-upper-half}. At contact~\eqref{eq:single-ridge-law} and the comparison error in~\eqref{eq:lamantin-common-phase} would give $h\geq c(\log d)^{\beta/2}$. Indeed the functions $(w_A+w_B)\cdot q/q_{\rm tot}$ have bounded hyperbolic gradient, and the error is $o((\log d)^{-\beta})$. But $\log d\geq c'(\log L+i)$ at the visit and $h\leq C(1+a_i)$. Decreasing $\delta$ before choosing $m_*$ rules this out. On a compact part of the chamber a ridge contact requires distance at most $C(\log d)^{-\beta}$ to a finite vertex, since the two meeting walls are transverse. We next remove precisely the corresponding neighborhoods in the unfolded plane.

\vskip.2cm
\noindent{\bf 3.} \emph{The cost of restricting the digits.}
Start with normalized length on $I$. At each block, given the past, take the conditional distribution of the next block under length and restrict it to~\eqref{eq:lamantin-digit-blocks}, normalizing within that block. We show that the normalizing probability is at least a constant $\pi_*>0$ independent of the past, $R$ and $L$. Indeed divide the second half into $m_*$ groups of comparable lengths. Specify one position in each group with digit in $[\delta R/2,\delta R]$ and at all other positions require
\begin{equation*}
 a_i<\delta\min\{R/2,(\log L+i)^{\beta/2}\}.
\end{equation*}
The density on an inverse branch varies by at most a factor four as in~\eqref{eq:lamantin-digit-tail}. Thus the specified range has conditional probability at least $c_\delta/R$ by its interval length in the next fractional coordinate. On the other positions the sum of the upper bounds for the conditional losses is at most
\begin{equation*}
 C_\delta\sum_{i\text{ in the block}}
      \bigl(R^{-1}+(\log L+i)^{-\beta/2}\bigr)\leq C'_\delta .
\end{equation*}
Each loss is less than $1/2$ for large $L$. The product of the lower bounds for the other positions is therefore bounded below. There are at least $c_{m_*}R^{m_*}$ disjoint choices of the specified positions. This proves the claim without independence of the digits.

The consistent probabilities of finite words define a probability $\sigma$ on infinite expansions. For any retained cylinder $J_0$ at the end of a block, including $I$ as the initial case, and any union $F$ of subcylinders decided within the next $b$ blocks, we have
\bel{eq:lamantin-block-cost}
 \sigma(F\mid J_0)\leq \pi_*^{-b}\frac{|F|}{|J_0|}.
\ee
Indeed the unconditioned ratios of interval lengths telescope before we divide by the successive probabilities. This applies also to a partially observed last block by summing over its completions. Up to digit $n$ there are at most $C+C\log(2+n)$ blocks. The Fibonacci bound for the convergent denominators makes every cylinder of depth $\lceil C_1\log(2/r)\rceil$ shorter than $r$ for $C_1$ sufficiently large. Those meeting an interval of length $r$ have total length at most $3r$. In particular for every such interval $J'$ with $0<r<1$ we obtain
\bel{eq:lamantin-endpoint-measure}
 \sigma(J')\leq C r\bigl(1+\log(1/r)\bigr)^C .
\ee
The global logarithmic loss in this bound need not be summable over the vertex neighborhoods. We therefore apply~\eqref{eq:lamantin-block-cost} again, starting at an intermediate depth.

\vskip.2cm
\noindent{\bf 4.} \emph{Excluding both finite vertices.}
Write $P(u)=P_{(y',u)}$. For each image $Z$ of a finite vertex let $b_Z(P)$ be the ideal endpoint of the ray from $P$ through $Z$. In a fixed smooth circle coordinate these maps have uniformly bounded derivatives on our compact set of base points. Indeed in the disk model send $P$ to the origin and normalize the image of $Z$ to modulus one. Its modulus before normalization is bounded below since the base points stay in the interior of the chamber a fixed distance from the vertices. The transformations and their inverses have uniformly bounded derivatives there and on the boundary. By taking $|\kappa|$ small in Step~{\bf 1}, the Lipschitz constant of $b_Z(P(u))$ in the endpoint chart near $I$ is less than $c_0/2$, uniformly in $Z$. Equivalently one can work with chord distance on the circle, decreasing $c_0$ in~\eqref{eq:lamantin-center-endpoint} by a fixed factor.

Fix a reference point in this compact set. Group the images by distance in $[n,n+1)$ from that point, $n\geq0$. Take $r_n=C_2(\log L+n)^{-\beta}$. We exclude on $I$ all rays from their respective $P(u)$ passing within $r_n$ of an image in group $n$. This covers any possible compact ridge contact by Step~{\bf 2} and~\eqref{eq:lamantin-common-phase}, with $C_2$ large enough. The initial parameter differs from zero by $o_L(1)$ by initial alignment and the distance estimate, so a possible short negative interval stays in the interior. For a fixed $Z$ the excluded endpoints satisfy
\begin{equation*}
 \operatorname{dist}_{\partial}\bigl(\xi(u),b_Z(P(u))\bigr)
     \leq C e^{-n} r_n .
\end{equation*}
Here $\operatorname{dist}_{\partial}$ is chord distance. The bound follows from the right triangle formula for the angle subtended by a hyperbolic ball, with sine at most $\sinh r_n/\sinh\operatorname{dist}(P(u),Z)$. By the two Lipschitz bounds the excluded subset for this image has diameter at most $Ce^{-n}r_n$ in $I$.

Take the longest completed block prefix of depth at most $c_3 n/\log(3+n)$, using just $I$ if no block fits. Every retained cylinder $J_0$ at this depth has $|J_0|\geq c e^{-n}$. Indeed if a block fits then $L\leq C n$, all digits so far are at most $C(1+n)$, and the denominator is at most the product of one plus each digit. Use $|J_0|\geq1/(2q^2)$ for its denominator $q$ and choose $c_3$ sufficiently small.

Only $C(1+e^n|J_0|)$ images can affect $J_0$. To verify this, take the base point of one endpoint in $J_0$. From this point all the relevant images have bearings in an arc of size $C(|J_0|+e^{-n}r_n)$ by~\eqref{eq:lamantin-center-endpoint} and the uniform Lipschitz bound for $b_Z$. They belong to a shell of bounded thickness. The distinct vertex images are uniformly separated by the reflected tiling, since the finite stars at its two vertex types contain balls of a fixed radius. Disjoint smaller balls about these images enlarge the arc by at most $Ce^{-n}$ and the shell by a constant. Integration of the hyperbolic area element in polar coordinates proves the claimed count.

Enlarge each excluded piece in $J_0$ to the cylinders meeting it at depth
\begin{equation*}
 n'=\bigl\lceil C_4(1+n+\log\log L)\bigr\rceil .
\end{equation*}
For $C_4$ large the Fibonacci bound makes their lengths at most $e^{-n}r_n$. The resulting union in $J_0$ has relative length at most $C r_n$. Between the selected prefix and $n'$ there are at most $C+C\log\log(3+n)$ further blocks. Indeed the completed depths after the fixed prefix are comparable to $2^h L$ at block number $h\geq1$. The last depth used, or $L$ if there is none, is at least $c\max\{L,n/\log(3+n)\}$. The ratio of $L+n'$ to this lower bound is $O(\log(3+n))$. Applying~\eqref{eq:lamantin-block-cost} within each $J_0$ and summing their masses gives a total exclusion bounded by
\bel{eq:lamantin-vertex-cost}
 C\sum_{n\geq0}\frac{(\log(3+n))^C}{(\log L+n)^\beta}=o_L(1).
\ee
This follows by dominated convergence. Thus at least half the mass remains on every vertical segment for $L$ sufficiently large. The measure depends on the segment only through the vertex exclusions. By the first contact argument of Steps~{\bf 1} and~{\bf 2}, every remaining endpoint yields an infinite development by Proposition~\ref{prop:lamantin-concentration}.

\vskip.2cm
\noindent{\bf 5.} \emph{Size of the set of centers.}
The set $E$ is Borel by the finite regular tests on a countable exhaustion in time. For each fixed $y'$, pull the remaining mass back by~\eqref{eq:lamantin-center-endpoint}. By~\eqref{eq:lamantin-endpoint-measure}, for every $0<s_0<1$ the mass of an interval of length $r$ is at most $C_{s_0}r^{s_0}$ uniformly in $y'$. For any countable cover of $E$ by balls of radii $r_i<1$, the sum of $r_i^{s_0}$ over the balls meeting any one vertical segment is bounded below by a positive constant. Integrate over $y'$ in the base of the box. Each projection has area at most $C r_i^2$, hence $\sum_i r_i^{2+s_0}\geq c_{s_0}>0$. Letting $s_0$ tend to one proves the dimension claim. This argument needs no measurable choice of the fiber measures.

On the other hand, ordinary length on the surviving part of a vertical segment has an absolutely continuous image under $\xi$ by~\eqref{eq:lamantin-center-endpoint}. The exceptional null set of endpoints in the digit estimates of Theorem~\ref{thm:lamantin-stop-finite} is independent of the starting point in the compact set. Indeed it is given by~\eqref{eq:lamantin-record-lower} and the eventual bound $a_i\leq i^2$, and the ensuing comparison of excursions is uniform in the starting point. For every endpoint outside that null set an infinite history would have unbounded count ratio. Thus each surviving slice has zero length. Fubini gives zero volume in $K$.

\vskip.2cm
\noindent{\bf 6.} \emph{The timelike phase space.}
We need control of distances in phase space since transport of volume alone gives no information on a null set. Use the coordinates $(x,p)$ of~\eqref{eq:observer-hamiltonian}. On the doubled tubes we have $\va^1\leq\va^2\leq\va^3$ by positivity of the symmetry wall heights. Choose two concentric open balls $B_0\Subset B_1$ of coordinate covectors with $|p(\ve_3)|\geq c>0$ on $B_1$ throughout the tubes. This is possible on our small box by choosing a covector nonzero on the initial third vector, the uniform approximation of the initial frame and its $o_L(1)$ variation in Proposition~\ref{prop:wall-variation-before-stop}. Spatial oscillation on the tubes is also $o_L(1)$.

Write $H$ for the Hamiltonian and $D$ here for differentiation in $(x,p)$. The vector with components $e^{-\vatot}$ and $e^{\va^i-\vatot}p(\ve_i)$ has norm $H\geq c e^{\va^3-\vatot}$. Its first two derivatives have size at most $C(2+t)^a e^{\va^3-\vatot}$ by the spatial bounds on the regular tubes, with a fixed $a$. The gravitational height is positive, so $\va^3\geq0$. Differentiation of the Euclidean norm and $\vatot-\va^3\geq2\hsub$ give, increasing $a$ if necessary,
\bel{eq:lamantin-phase-derivatives}
 |D H|+|D^2 H|\leq k(t),\qquad
 k(t)=C(2+t)^a e^{-2\hsub(t)},\qquad
 \int_{t_0}^\infty k(t)\,dt=o_L(1).
\ee
The rates in~\eqref{eq:common-switching} grow at least as a positive power, and the estimates through order two used here have polynomial costs uniform for the preparation. We retain the sharper speed bound $|\dot x|_{\hat g}\leq\ell(t)$, where $\hat g=g_{\ehat}$.

For $y\in E$ and $p_\infty\in\overline{B_0}$ prescribe $(y,p_\infty)$ at times $t_0+j$ and solve backwards. Up to a possible first exit, the speed bound gives $\operatorname{dist}_{\hat g}(x(t),y)\leq\int_t^{t_0+j}\ell(v)\,dv\leq r(t)/3$. This excludes a spatial exit without requiring positive volume or compactness of $E$. By~\eqref{eq:lamantin-phase-derivatives} the covector stays in a fixed closed ball inside $B_1$ containing $\overline{B_0}$ in its interior, for $L$ large. Extract a subsequence at $t_0$. Continuous dependence on each finite interval, with the strict interior margin, gives a single geodesic with
\bel{eq:lamantin-terminal-distance}
 \operatorname{dist}_{\hat g}(x(t),y)\leq r(t)/3,\qquad
 |p(t)-p_\infty|\leq\int_t^\infty k(v)\,dv .
\ee
Thus both prescribed limits are attained. Let $\mathcal A$ consist of all initial points with a global trajectory in the common development satisfying these bounds, the closed covector restriction and $(y,p_\infty)\in E\times\overline{B_0}$ as limits. This is Borel by finite-time continuity and countably many tests at rational times, using the Borel limit on the set of convergence.

We check the modulus of continuity of the limit map on $\mathcal A$. For two initial points at coordinate distance $h$ compare until $r(t)=C_*h$, starting with $h<r(t_0)/C_*$. As long as the spatial segment joining the points stays in the first doubled tube, Gronwall's inequality with~\eqref{eq:lamantin-phase-derivatives} bounds their phase distance by $C h$. By~\eqref{eq:lamantin-terminal-distance} and equivalence of the spatial metrics in this chart, choosing $C_*$ large closes this comparison up to the indicated time. The remaining distance in position is $O(h)$. For every $0<\alpha<1$, H\"older's inequality gives
\begin{equation*}
 \int_t^\infty k(v)\,dv
 \leq C\Bigl(\int_t^\infty\ell(v)\,dv\Bigr)^\alpha
 \Bigl(\int_{t_0}^\infty(2+v)^{a/(1-\alpha)}\ell(v)\,dv\Bigr)^{1-\alpha}
 \leq C_\alpha r(t)^\alpha .
\end{equation*}
Thus the limit map is $\alpha$-H\"older for every $\alpha<1$ at fixed $L$. Its image has dimension six by the covering argument of Step~{\bf 5}, integrating also over $p_\infty$ in the ball. A cover by balls of radii $h_i$ maps to a cover by balls of radii $C_\alpha h_i^\alpha$. Hence $\dim_{\rm H}\mathcal A\geq6\alpha$ for every $\alpha<1$.

For a nonnegative continuous compactly supported test function, its integral after composition with the finite-time flow over $\mathcal A$ is bounded by its integral over the full phase chart, by injectivity and preservation of Liouville volume. Passing to the limit by Fatou's lemma gives the same domination for the limit map. Hence the pushforward of Liouville measure restricted to $\mathcal A$ is dominated by Lebesgue measure in the phase chart. It is carried by $E\times\overline{B_0}$, a Borel set of measure zero by Step~{\bf 5}. Thus $\mathcal A$ also has zero volume.

\vskip.2cm
\noindent{\bf 7.} \emph{The development and the law.}
The moving balls of radius $r(t)$ are contained in the doubled tubes by~\eqref{eq:lamantin-terminal-distance}. They have the strict spacelike margin of~\eqref{eq:elephant-radius}. At each center we also restrict to the ball of radius $r(t)$ about the constant normal line, using its doubled tube for the extension. The finite continuation estimates in Proposition~\ref{prop:lamantin-concentration} hold on every slab with the same constants. In particular the rolling bounds through order two hold. At the polynomial radius $z=(2+t)^{-D_0}$ the amplitudes $\Xi_{\va},\Xi_{\vS}$ are polynomial and $\Xi_{\ve}$ is bounded. The definition~\eqref{equa-Phitwo} gives $\Phi_2\lesssim(2+t)^a e^{-\hsub/2}$ for a fixed $a$, since $e^{4\hstop}$ is a power of the logarithm. Also $\Xi_{\va}r/z=o_L(1)$ by~\eqref{eq:elephant-radius}. These estimates give~\eqref{eq:rolling-parameter-bounds} for large $L$. The logarithms of the polynomial bounds and of the inverse pointwise radius are $o(\hsub)$ for the chosen rates. The growth conditions~\eqref{eq:ibis-time-rate} and~\eqref{eq:inext-admissible-rates} follow from the positive power growth of the switching rate and the logarithmic thickness. Theorem~\ref{thm:rolling-inextendibility} and Proposition~\ref{cor---inf-grav-boun} give the stated geometric conclusions.

All the constructions were for a fixed datum satisfying the uniform initial margins and approximation estimates of the preparation. To transfer the conclusion, take a compact subset of positive probability of the restricted parameter and noise space of one component, contained in the set where these initial estimates hold. This is possible by inner regularity in the separable spaces of the construction. The projected map is continuous there and its compact image consists entirely of data just treated. Absolute continuity of that component with respect to the corresponding original law in Proposition~\ref{prop:elephant-joint-law} gives positive probability to the same image. We have selected the law once, before taking any time limit.

\vskip.2cm
\noindent{\bf 8.} \emph{Kasner geometry and the BKL map.}
Fix one of the data just obtained and an initial phase in $\mathcal A$. Write $x(t)$ for the observer and $y\in E$ for its limiting position. We verify the geometric conclusions of~\autoref{thm:BKL-fraction} for this observer. We use the deterministic arguments in Steps~{\bf 2} and~{\bf 3} of the proof of~\autoref{thm:elephant-observers} separately at each $y$, independently of the volume of $E$.

For a causal curve $z$ ending at $x(T)$, the speed bound of Step~{\bf 6} and~\eqref{eq:elephant-radius} give, back to $t_0$,
\be
 \operatorname{dist}_{\hat g}(z(t),x(t))
 \leq 2\int_t^T\ell(v)\,dv
 =\tfrac23\bigl(r(t)-r(T)\bigr).
\ee
Indeed, up to a first exit backwards this estimate keeps the curve strictly inside the observer ball. By~\eqref{eq:lamantin-terminal-distance} the closure of that ball lies within distance $4r(t)/3$ of $y$. We make the comparisons on the balls of radius $3r(t)/2$ about $y$, inside the doubled balls.

Since $y$ reaches neither level, Steps~{\bf 1} and~{\bf 3} in the proof of~\autoref{prop:lamantin-concentration} apply on every finite interval with uniform bounds. In particular the heights are nonnegative, the velocity is future timelike and $\rho^2\asymp 2+t$. By~\eqref{eq:relative-wall-factor} and Step~{\bf 7}, $(1+|\va|)\Phi_{2,\mathrm{rel}}$ is bounded by a polynomial times $e^{-c(2+t)^{1/6}}$. Thus both parts of~\autoref{lem:global-ridge-squeezing} apply for large $L$. Since $\fsub(u)\gtrsim\sqrt u$ at infinity, the first case of~\autoref{prop:basic-bounds-frame} gives convergence of the Iwasawa frame and coframe on the normal line through $y$ to mutually dual bases. In the spatial identification by normal flow, the differences of both matrices between $y$ and $x(t)$ are bounded by $C(2+t)^a r(t)=o(1)$ by the spatial derivative estimates. The limits along the observer are therefore the same.

Take the switching times at $y$ and put $S=2+t_{2k}$. The preparation gives~\eqref{eq:initial-kasner-cut}. The bounds of Step~{\bf 7} and the preceding squeezing estimates give the hypotheses of~\autoref{prop:finite-passage}. By~\eqref{eq:passage-size-ridge} and $\rho\leq\vatot$, throughout this epoch and the following bounce one has
\be
 2+t\lesssim S(1+\log S)^{3\beta}.
\ee
This holds up to any observation, so both intervals end in finite time. At wall $A$ put $z_A=w_A\cdot\va$, $v=w_A\cdot\vb$ and $\mu^2=v^2+4C_A^2e^{-2z_A}$. The incoming speed $-v$ has the inverse polynomial lower bound~\eqref{eq:three-log-speed}, while $v\geq 2\del_t\hsub/3>0$ at the first exit. By~\autoref{prop:rolling-wall-coefficient} and~\eqref{eq:relative-wall-remainders}, the variation of $\mu^2$ is $O(e^{-cS^{1/6}})$, since the active force cancels upon differentiation and every other wall is separated. At each zero of $v$ we have $\del_t v=\mu^2+O(e^{-cS^{1/6}})>0$. Thus there is exactly one turn.

Use the corrected unfolded velocity $B$ of~\eqref{eq:unfolded-cutoff} along this line. On $D\leq\rho<2D$ the matrices $U^{\pm1}$ are polynomially bounded and $-G(P_y,B)\asymp L^{-1}$ by Step~{\bf 3} in the proof of~\autoref{prop:lamantin-concentration}. Before normalization, the same calculation gives
\bel{eq:hausdorff-unfolded-tail}
 |\del_t B|+|G(B,B)|\lesssim e^{-cD^{1/3}},\qquad
 |B-B_\infty|\lesssim e^{-c'D^{1/3}} .
\ee
Indeed, near the turn~\eqref{eq:unfolded-incoming} agrees on both sides, and its squared norm is $G(\vb,\vb)+2C_A^2e^{-2z_A}$. On the transition region $z_A\geq\hsub/5$ one uses $\mu-|v|=4C_A^2e^{-2z_A}/(\mu+|v|)$ and the lower bound for $\mu$. The free portions are covered by~\eqref{eq:relative-wall-remainders}. Integrating over intervals of length $O(D^2)$ and summing over successive dyadic radii gives the limit and the second estimate. Hence $B_\infty$ is a nonzero future null vector.

Let $U_k$ be the ordered product of the first $k$ reflections, with $U_0=\mathrm{Id}$. At both endpoints of the free epoch starting at $t_{2k}$ we have $B=U_{k-1}^{-1}\vb(t,y)$. By~\eqref{eq:hausdorff-unfolded-tail} and the spatial oscillation bound, $\vb$ differs from $b_{0,k}=U_{k-1}B_\infty$ there by $O(e^{-cS^{1/6}})$ on the balls. In particular the sign at entry is preserved. For the $k$-th turn, at wall $A=A_k$, the reference velocities satisfy exactly
\bel{eq:hausdorff-reference-map}
 b_{0,k+1}=U_k B_\infty=R_A U_{k-1} B_\infty=R_A b_{0,k}.
\ee
At a symmetry wall the two corresponding axes are interchanged. At wall $1$, $w_1\cdot b=2b^1$ and the raised normal is $(1,-1,-1)$. Thus for $p_i=b_{0,k}^i/b_{0,k,\mathrm{tot}}$ the next exponents are
\be
 (p_1',p_2',p_3')=\frac{(-p_1,p_2+2p_1,p_3+2p_1)}{1+2p_1},
\ee
which is~\eqref{intro-Kasner-jump}. The denominator is positive since the reflection preserves the future null cone.

We verify that these same references give metric comparisons in the orthonormal frames of the models. On the free epoch take $\va(t_{2k},x)+(t-t_{2k})b_{0,k}$. The initial velocity error times the duration and the twice integrated free force are $O(e^{-cS^{1/6}})$ after decreasing $c$. The adapted coframe in~\eqref{eq:kasner-adapted-coframe} gives the same accuracy by~\autoref{prop:rolling-Kasner-approx}. On a gravitational bounce freeze the actual entrance data. The force remainder and $\mu\bigl|\del_t\log |C_1|\bigr|$ are exponentially small by the active coefficient bound and the separation of the other walls. The polynomial duration therefore gives the same accuracy for the exponents by~\autoref{prop:rolling-bounce-comparison}. All symmetry gaps are inactive and the frozen gaps are concave by~\eqref{eq:gravitational-gap-concavity}. The coframe estimate follows by integration from a maximum of each gap on the interval of presence of $x$.

On a symmetry bounce $I$ at wall $m$, put $h_I=\sup_I\hsub$ and $d_I=\inf_{t\in I,\,x\in\Mcal_t}\fsub(\vatot(t,x))$. We have $h_I=o(d_I)$ by~\eqref{eq:three-coframe-separation}. Every inactive height is at least $2d_I-3h_I/4$. In dimension three each discarded shear weight contains an inactive symmetry wall and each torsion weight contains the gravitational wall. Thus the errors in the frozen exponents and in $J_m=2C_m e^{-2z_m}$ are $O(e^{-c d_I})$ as in Step~{\bf 4} of the proof of~\autoref{cor:geodesic-rolling-law}.

More explicitly, write $\del_t F=F A$ for the frame equation, let $E_{m-1,m}$ be the matrix unit and put
\be
 V=\mathrm{Id}+E_{m-1,m}\int_{\inf I}^t J_m(u)\,du,\qquad
 \del_t(FV^{-1})=(FV^{-1})\,V(A-J_m E_{m-1,m})V^{-1}.
\ee
The last coefficient matrix has entries only in positions $(1,3),(2,3)$ for $m=2$, or $(1,2),(1,3)$ for $m=3$. Replacing the two active frozen exponents by their mean gives affine exponents $\bar a^i$. Each remaining entry weighted by $e^{\bar a^j-\bar a^i}$ retains one inactive gap in the decay, up to a factor polynomial in $S$ times $e^{C h_I}$. Integrating from the maxima of these affine gaps as in~\eqref{eq:kasner-adapted-coframe} gives a unit upper triangular matrix $M$ such that $FV^{-1}M$ is independent of time. Define $V_{\rm fro}$ by replacing $J_m$ with $J_m^{\rm fro}$ in $V$. The comparison frame $FV^{-1}MV_{\rm fro}$ has matrix $V^{-1}MV_{\rm fro}$ in the true frame. Passing back to the frozen gaps costs at most the same factor, since $V-V_{\rm fro}=O(e^{-c d_I})$. The orthonormal metric error is therefore $O(e^{-c'd_I})$. The time-independent diagonalization of~\autoref{prop-Kasnergeom} gives affine velocities even before imposing the null constraint. Ordered at entry, they differ from the incoming velocity by $O(e^{-cS^{1/6}})$, since $\mu+v=4C_m^2e^{-2z_m}/(\mu-v)$ there. Replacing them by $b_{0,k}$ in that coframe and adjusting the lapse costs at most the velocity error times the polynomial duration, up to a constant. This gives a generalized Kasner domain through the symmetry bounce, with the permutation in~\eqref{eq:hausdorff-reference-map}.

Finally, each complete bounce increases the active height by at least $\hsub(t_0)/3$, so bounded speeds on compact time intervals preclude accumulation of switches. At a switching slice the closed observer ball lies strictly inside the comparison balls. The models extend across the slice on a spatial neighborhood of this compact set. By continuity we can enlarge the adjacent domains slightly, with at most twice their positive error bounds, taking each extension shorter than a third of either neighboring interval. This gives a locally finite open covering, relative to the development at $t_0$, of the entire causal past of the observer. The errors tend to zero and infinitely many bounces are gravitational by Step~{\bf 7}. This proves the remaining assertions of~\autoref{thm:BKL-fraction} in dimension three.
\end{proof}

\paragraph*{Acknowledgments.}

The origins of this work go back to November 2015, when we learned about the BKL conjecture from Thibault Damour during the conference celebrating the centenary of Einstein's general theory of relativity at the Institut Henri Poincaré\footnote{Thibault Damour's lecture, entitled ``Through a glass darkly: the structure of cosmological singularities,'' was delivered on November 19, 2015. The conference program is available at \url{https://philippelefloch.org/gr-celebration/}.}.
This conference was part of a three-month program in mathematical general relativity organized by Lars Andersson, Sergiu Klainerman, and the second author. We are particularly grateful to Thibault Damour for having introduced us to this fascinating problem. Over the past decade, we gradually developed a number of geometric and analytical tools with this longstanding problem in mind, including the notion of blending singularities in Lorentzian geometry, the \STabLe\ formulation of the Einstein equations, the mathematical analysis of Lorentzian billiards, and more recently the localization of solutions to the Einstein constraints. The authors are grateful to Scott Armstrong for a discussion in January 2026 on randomness in PDEs,\footnote{The discussion took place at Sergiu Klainerman's 75th birthday conference ``Partial Differential Equations, Analysis and Geometry'' at IHES.} which motivated us to select observers probabilistically.

This research began while the first author (BLF) was a research fellow at the Princeton Center for Theoretical Science (PCTS), Princeton University, and the second author (PLF) was a visiting research fellow at the Courant Institute of Mathematical Sciences, New York University. Part of this work was also carried out during visits to the Simons Center for Geometry and Physics, Stony Brook University, and the Institut Mittag-Leffler, Stockholm. Over the years, we have been fortunate to work in the exceptional scientific environments of our respective laboratories in Paris, the Laboratoire de Physique Théorique et Hautes Énergies (LPTHE) and the Laboratoire Jacques-Louis Lions (LJLL). Our research positions at the Centre National de la Recherche Scientifique (CNRS), and the freedom they have afforded us to pursue an ambitious long-term research program, have been essential to the realization of this project. We warmly thank our colleagues in both laboratories for their support and for the intellectually stimulating atmosphere they have fostered, especially Emmanuel Trélat, Sylvain Lacroix, and Boris Pioline.

\paragraph{Funding sources.}
During the final stage of this project, the authors were supported by the research project \emph{Einstein-PPF}, funded by the Agence Nationale de la Recherche (ANR-23-CE40-0010), and by the Marie Skłodowska-Curie Staff Exchanges project \emph{EinsteinWaves}, funded by the European Union under the Horizon Europe programme (grant agreement No.~101131233).

\paragraph*{Use of AI.}
All of the mathematical structures and proof strategies in this work are our own and were developed over an eight-year period 2018--2026. After bringing these ideas together, we benefited in the final stages of writing from recent advances in artificial intelligence. Reluctantly, we decided to use OpenAI's ChatGPT~6.1--6.3 to organize the manuscript more efficiently, explore variants of our arguments, and check calculations more quickly. We see a lasting role for AI in helping mathematicians develop and communicate their ideas, especially when they tackle a problem that has yet to be formulated rigorously and requires novel mathematical insight. In our experience, the discovery of ideas such as those underlying this work still requires uniquely human insight.

\appendix

\section{Explicit \STabLe\ equations}
\label{sec:explicit-equations}

\subsection{Constraint and evolution operators}

\paragraph{Constraint operators.}
We give the explicit constraint and evolution operators in the \STabLe{} variables. We display the dependence on the metric exponents and the spatial frame so that the wall factors and the differential orders in the hierarchical formulation can be read directly from the equations. By~\autoref{thm:stable-equations}, the Einstein equations in the billiard-time gauge are equivalent to the vanishing of constraint operators $\Iscr_i^j$, $\Cscr_{jk}$, $\Hscr$, $\Jscr_i$, evolution operators $\Sscr_i{}^j$, $\Tscr^i{}_{jk}$, $\Ascr^i$, $\Bscr^i$, $\Escr_i$, and the lapse operator~$\Lscr$.
These operators yield the decompositions in~\autoref{sec:equations}.
The Iwasawa and commutator operators are
\be
\Iscr_i^j  \coloneqq \delta_{i\leq j} \ehat^{*j}(\ve_i) - \delta_i^j,\qquad \Cscr_{jk}  \coloneqq [\ve_j,\ve_k] - \smallsum_i \vT^i{}_{jk} \ve_i .
\ee
The Hamiltonian operator involves the Wheeler--de Witt metric $G_{ij} = \delta_{ij}-1$, a potential $\Ucal^{\neq} = \Ucal_{\vS}+ \Ucal^{\neq}_{\vT}$, and derivative terms. Its expression is
\bel{Hscr-explicit}
\aligned
\Hscr & \coloneqq G(\vb,\vb) + 2 \,\Ucal_{\vS} + 2 \,\Ucal^{\neq}_{\vT} + \smallsum_i \wtot{i}{} \Rbb_i,
\\
\Ucal_{\vS}
& \coloneqq \frac{1}{4} \smallsum_{i<j} \wt{i}{j} (\vS_i{}^j)^2
\\
\Ucal^{\neq}_{\vT}
& \coloneqq \frac{1}{8} \smallsum_{i,j,k} \delta_{i\neq j} \delta_{i\neq k} \delta_{j\neq k} \Bigl( \wtot{j,k}{i}(\vT^i{}_{jk})^2 + 2 \wtot{k}{} \vT^i{}_{jk} \vT^j{}_{ik} \Bigr),
\\
\Rbb_i & \coloneqq
- 2 \, \ve_i\bigl(\ve_i(\vatot - \va^i) - \vT_i\bigr)
+ (\ve_i(\vatot-2 \va^i) - \vT_i)^2
+ \smallsum_j (1-2 \delta_{ij}) (\ve_i(\va^j) - \vT^j{}_{ji})^2 .
\endaligned
\ee
The momentum operator is
\bel{Jscr-explicit}
\aligned
\Jscr_i & \coloneqq 2 G(\vb,\ve_i(\va)) + 2 \smallsum_j (\vb^i - \vb^j) \vT^j{}_{ji}
+ \smallsum_{j,k} (\vS_j{}^k + \wt{k}{j} \vS_k{}^j) (\vT^j{}_{ik} + \delta_{ij} \vT_k)
\\
& \quad\, + 2 \ve_i(\vb^i- \vbtot) + \smallsum_j \bigl( \ve_j(\vS_i{}^j) + \ve_j\bigl( \wt{j}{i} \vS_j{}^i\bigr) \bigr) .
\endaligned
\ee
The lapse condition in the billiard-time gauge is
\bel{Lscr-exact}
\Lscr\coloneqq\vL e^{\vatot}-1=0.
\ee

\paragraph{Evolution operators.}
We use $\Nbf= \del_t$ in the billiard-time gauge.
The frame and torsion evolution operators, and the trace $\Tscr_j = \smallsum_i \Tscr^i{}_{ij}$, are
\bel{exact-evol-1}
\aligned
\Escr_j & \coloneqq \Nbf(\ve_j) - \smallsum_i \delta_{i<j} \wt{i}{j} \vS_i{}^j \ve_i,
\\
\Tscr^k{}_{ij}
& \coloneqq \Nbf(\vT^k{}_{ij})
+ \smallsum_m \bigl( \wt{m}{i} \vS_m{}^i \vT^k{}_{jm} - \wt{m}{j} \vS_m{}^j \vT^k{}_{im} + \wt{k}{m} \vS_k{}^m \vT^m{}_{ij} \bigr) \\
&  \quad\, - \ve_i\bigl(\wt{k}{j} \vS_k{}^j\bigr) + \ve_j\bigl(\wt{k}{i} \vS_k{}^i\bigr) ,
\\
\Tscr_j
& \coloneqq \Nbf(\vT_j)
+ \smallsum_{i,m} \bigl( \wt{m}{i} \vS_m{}^i \vT^i{}_{jm} + \wt{i}{m} \vS_i{}^m \vT^m{}_{ij} \bigr)
- \smallsum_i (\ve_i+ \vT_i) \bigl(\wt{i}{j} \vS_i{}^j\bigr) .
\endaligned
\ee
The metric exponent and velocity evolution operators are
\be
\aligned
\Ascr^i & \coloneqq \Nbf(\va^i) - \vb^i,
\\
\Bscr^i & \coloneqq \Nbf(\vb^i) + \frac{\del\Ucal^{\neq}}{\del\va_i}
- \smallsum_k \delta_{k\neq i} \wtot{k}{} \bigl(\ve_k + \vT_k + \ve_k(2 \,\va^k - 2 \,\vatot) \bigr) ( \ve_k(\va^i) - \vT^i{}_{ik} )
\\
& \quad\, + \wtot{i}{} \Bigl(
\ve_i\ve_i(\va^i-2 \vatot)
+ \ve_i(\vatot- \va^i)^2
+ \smallsum_k \delta_{k\neq i} (\ve_i(\va^k) - \vT^k{}_{ki})^2
+ \ve_i(\vT_i)
+ \vT_i\ve_i(\va^i)
\Bigr) .
\endaligned
\ee
Finally, the shear evolution operator is
\be
\aligned
\Sscr_i{}^j & \coloneqq \Nbf(\vS_i{}^j)
- \delta_{i<j} \sum_k \wt{k}{i} \vS_k{}^i \vS_k{}^j
+ \delta_{i<j} \sum_k \wt{j}{k} \vS_i{}^k \vS_j{}^k \\
& \quad\, - \delta_{i<j} \smallsum_{k,m} \delta_{i,j,k,m\text{ distinct}} \Bigl( \frac{1}{2} \wtot{k,m}{i} \vT^i{}_{km} \vT^j{}_{km} - \wtot{j,m}{k} \vT^k{}_{mi} \vT^k{}_{mj} - \wtot{j}{} \vT^k{}_{mi} \vT^m{}_{kj} \Bigr) \\
& \quad\, +
\delta_{i<j} \smallsum_k \delta_{k\not\in\{i,j\}} \Bigl(
\wtot{j}{} \vT^k{}_{ij} (\vT^j{}_{jk} - \vT^i{}_{ik})
+ 2 \wtot{j}{} (\ve_i(\va^k) - \vT^k{}_{ki}) (\ve_j(\va^k) - \vT^k{}_{kj}) \\
& \qquad\quad + \wtot{k,j}{i} \bigl(\ve_k + \vT_k + \ve_k(2 \,\va^k + 2 \,\va^j - 2 \,\va^i - 2 \,\vatot) + \vT^i{}_{ik} - \vT^j{}_{jk} \bigr) (\vT^i{}_{jk}) \\
& \qquad\quad + \wtot{k}{} \bigl(\ve_k + \vT_k + \ve_k(2 \,\va^k + 2 \,\va^i - 2 \,\va^j - 2 \,\vatot) + \vT^j{}_{jk} - \vT^i{}_{ik} \bigr) (\vT^j{}_{ik}) \Bigr)
\\
& \quad\,
+ 2 \delta_{i<j} \wtot{j}{} \Bigl(
\ve_j\ve_i(-2 \vatot+2 \va^j)
+ \ve_j\bigl(\vT_i- \vT^j{}_{ji} \bigr) \\
& \qquad\quad + \ve_i(\vatot) \ve_j(\vatot) + \vT^i{}_{ij} \ve_i(\va^j- \va^i) \\
& \qquad\quad - \bigl(2 \ve_j(\va^i) - \vT^i{}_{ij} \bigr) \bigl(\ve_i(2 \vatot- \va^i- \va^j) - \vT_i+ \vT^j{}_{ji} \bigr) \Bigr)_{\sym(i,j)} .
\endaligned
\ee

\paragraph{Operators for a general lapse.}
The constraint operators above are independent of the lapse. To use the evolution operators before imposing the billiard-time gauge, keep $\tL= \vL e^{\vatot}$ and $\Nbf= \tL^{-1} \del_t$ in all time derivatives. The frame and exponent operators have exactly the displayed form. In the torsion operator in~\eqref{exact-evol-1}, add
\be
-\ve_i(\log\tL)\wt{k}{j} \vS_k{}^j+ \ve_j(\log\tL)\wt{k}{i} \vS_k{}^i.
\ee
The respective terms to be added to the velocity and shear operators are
\be
e^{2(\va^i-\vatot)}\Lbb(\ve_i,\ve_i),\qquad
2 \delta_{i<j}e^{2(\va^j-\vatot)}\Lbb(\ve_i,\ve_j),
\ee
where the temporary notation $\Lbb$ stands for the covariant two-tensor
\be
\Lbb \coloneqq \vL^{-1} \nabla d\vL-e^{\vatot} \nabla d(e^{-\vatot}) = \nabla d\log\tL+d\log\tL\otimes d\log\tL-d\vatot\otimes d\log\tL-d\log\tL\otimes d\vatot.
\ee
Indeed, the evolution equation for the volume-rescaled Weingarten map $\hache\vK^\sharp$ contains the term $-e^{-2 \vatot} \vL^{-1}(\nabla d\vL)^\sharp$ in $\Nbf(\hache\vK^\sharp)$. Its other terms and the algebraic change of frame are independent of the lapse when written using~$\Nbf$. The torsion correction follows by taking the commutator of $\ve_i,\ve_j$ with the frame evolution. Thus these formulas recover the general-lapse operators without choosing a time foliation. The linearized general-lapse operators are obtained by differentiating these formulas, with $\Nbf'=- (\log\tL)'\Nbf$; in particular, at a billiard-time reference solution, the variation of~$\Lbb$ is $\nabla d(\log\tL)'-d\vatot\otimes d(\log\tL)' -d(\log\tL)'\otimes d\vatot$. The formulas below concern variations preserving the billiard-time gauge $\tL=1$.

\subsection{Linearized operators}
\label{sec:explicit-linearized}

\paragraph{Notation.}
We linearize each of the Einstein equations in the billiard-time gauge.
As in~\autoref{subsec:linearized-variables-reference}, we evaluate the linearized operators on $U'=(\vS',\vT',\va',\vb',P')$, suppressing this argument below. With $\xi'=P^{-1}P'$ we have
\bel{xip-Lprime}
\ve'_j= \smallsum_i\xi'^i_j\ve_i,\qquad
\vL'=-\vL\vaptot.
\ee
The reference frame~$\ehat$ and $\Nbf= \del_t$ are fixed under linearization.

The linearized equations state the vanishing of linearized constraint operators $\dIscr_i^j$, $\dCscr_{jk}$, $\dHscr$, $\dJscr_i$, linearized evolution operators $\dSscr_i{}^j$, $\dTscr^i{}_{jk}$, $\dAscr^i$, $\dBscr^i$, $\dEscr_i$, and the linearized lapse operator~$\dLscr$.
To avoid excessively long expressions, we denote by $\lin^p_{m;l}$ (cf.\ \autoref{def--linear-difrd}) a sum of terms of the form $\omega\pi\nu$ where
\bei
\item $\omega$ is a product of dominant exponentials with at least $p$ distinct factors;
\item $\pi$~is a monomial in the components of $(\vS,\vT,\va,\vb,\vL^{\pm 1},\log\vL,\ve)$ and their spatial derivatives;
\item $\nu$ is one of the basic linearized variables or a spatial derivative of it;
\item the differential order of~$\nu$ is at most~$l$;
\item the total differential order (of $\pi$ and $\nu$) is at most~$m$.
\eei
Here we shall write in this condensed form all terms that are simultaneously subdominant ($p\geq 2$) and of low differential order in the linearized variables ($l=0$ or $l=1$ depending on the equation).

\paragraph{Linearized constraint operators.}
The linearized Iwasawa operator, and an interesting contraction of it, are
\be
\dIscr_i^j = \delta_{i\leq j} \ehat^{*j}(\ve'_i),
\qquad
\delta_{i\leq k} \smallsum_j \ve^{*k}(\ehat_j) \dIscr_i^j
= \delta_{i\leq k} \xi'^k_i .
\ee
Their vanishing implies that only $\xi'^k_i$ with $i>k$ may be non-zero.
The linearized commutator constraint is as follows (using $\Cscr_{jk}=0$ in the second equality):
\be
\aligned
\dCscr_{jk}
& =[\ve_j,\ve'_k] - [\ve_k,\ve'_j] - \smallsum_i \vT'^i{}_{jk} \ve_i - \smallsum_i \vT^i{}_{jk} \ve'_i
\\
& = \sum_i \bigl( \ve_j(\xi'^i_k) - \ve_k(\xi'^i_j) - \vT'^i{}_{jk} \bigr) \ve_i \\
& \quad + \sum_m \sum_i \bigl( - \vT^i{}_{jk} \xi'^m_i - \vT^m{}_{ij} \xi'^i_k + \vT^m{}_{ik} \xi'^i_j \bigr) \ve_m .
\endaligned
\ee

The linearized Hamiltonian operator involves the metric $G_{ij} = \delta_{ij}-1$ and the potential $\Ucal^{\neq}$ of~\eqref{Hscr-explicit}. It is given by
\be
\aligned
\dHscr & = 2 G(\vb,\vb') + 2 \sum_i \frac{\del\Ucal_{\dom}}{\del\va^i} \va'^i
+ \sum_i \wtot{i}{} 2 \ve_i\bigl(\vT'_i + \ve_i(\va'^i - \vaptot)\bigr) \\
& \quad + \sum_{i<j} \wt{i}{j} \vS_i{}^j \vS'_i{}^j
+ \frac{1}{2} \sum_{i,j,k} \delta_{i\neq j} \delta_{i\neq k} \delta_{j\neq k} \Bigl( \wtot{j,k}{i} \vT^i{}_{jk} \vT'^i{}_{jk} + 2 \wtot{k}{} \vT^i{}_{jk} \vT'^j{}_{ik} \Bigr) \\
& \quad + \sum_{i,j} \wtot{i}{} 2 (1-2 \delta_{ij}) \Bigl(\ve_i(\vatot-2 \va^i+ \va^j) - \vT_i- \vT^j{}_{ji} \Bigr)\bigl(\ve_i(\va'^j) - \vT'^j{}_{ji} \bigr) \\
& \quad - \sum_{i,j} \wtot{i}{} 2 \ve_j(\vatot - \va^i) \ve_i(\xi'^j_i)
+ \lin^2_{2;0}
\\
& = 2 G(\vb,\vb') + 2 \sum_i \frac{\del\Ucal_{\dom}}{\del\va^i} \va'^i
+ \sum_i \wtot{i}{} 2 \ve_i\bigl(\vT'_i + \ve_i(\va'^i - \vaptot)\bigr) \\
& \quad + \wtot{n-1,n}{1} \vT^1{}_{(n-1)n} \vT'^1{}_{(n-1)n} + \sum_j \delta_{j\geq 2} \wt{j-1}{j} \vS_{j-1}{}^j \vS'_{j-1}{}^j + \lin^2_{2;1} .
\endaligned
\ee
The linearized momentum operator is
\be
\aligned
\dJscr_i & = 2 G(\vb',\ve_i(\va)) + 2 G(\vb,\ve'_i(\va)) + 2 G(\vb,\ve_i(\va')) \\
 & \quad + 2 \smallsum_j (\vb'^i - \vb'^j) \vT^j{}_{ji} + 2 \smallsum_j (\vb^i - \vb^j) \vT'^j{}_{ji} \\
& \quad + \smallsum_{j,k} \Bigl(\vS'_j{}^k + \wt{k}{j} \bigl(\vS'_k{}^j+2(\va'^k- \va'^j)\vS_k{}^j\bigr) \Bigr) (\vT^j{}_{ik} + \delta_{ij} \vT_k) \\
& \quad + \smallsum_{j,k} (\vS_j{}^k + \wt{k}{j} \vS_k{}^j) (\vT'^j{}_{ik} + \delta_{ij} \vT'_k) + 2 \ve'_i(\vb^i- \vbtot) + 2 \ve_i(\vb'^i- \vbptot) \\
& \quad + \smallsum_j \Bigl( \ve'_j\bigl(\vS_i{}^j + \wt{j}{i} \vS_j{}^i\bigr) + \ve_j\bigl(\vS'_i{}^j + \wt{j}{i} (\vS'_j{}^i + 2(\va'^j- \va'^i)\vS_j{}^i)\bigr) \Bigr) .
\endaligned
\ee
Differentiating~\eqref{Lscr-exact}, we obtain the algebraic condition already stated in~\eqref{xip-Lprime}
\be
\dLscr=e^{\vatot}(\vL'+ \vL\vaptot)=0.
\ee
\paragraph{Linearized evolution operators.}
The linearized frame and torsion evolution operators are most conveniently written in full:
\be
\dEscr_j
= \Nbf(\ve'_j) - \smallsum_i \delta_{i<j} \wt{i}{j} \bigl( (2 \va'^i-2 \va'^j) \vS_i{}^j \ve_i + \vS'_i{}^j \ve_i + \vS_i{}^j \ve'_i \bigr),
\ee
and
\be
\aligned
\dTscr^k{}_{ij}
& = \Nbf(\vT'^k{}_{ij}) - \ve_i\Bigl(\wt{k}{j} \bigl((2 \va'^k-2 \va'^j) \vS_k{}^j + \vS'_k{}^j\bigr)\Bigr) - \ve'_i\bigl(\wt{k}{j} \vS_k{}^j\bigr) \\
& \quad + \ve_j\Bigl(\wt{k}{i} \bigl((2 \va'^k-2 \va'^i) \vS_k{}^i + \vS'_k{}^i\bigr)\Bigr) + \ve'_j\bigl(\wt{k}{i} \vS_k{}^i\bigr) \\
& \quad + \smallsum_m \wt{m}{i} \bigl( (2 \va'^m-2 \va'^i) \vS_m{}^i \vT^k{}_{jm} + \vS'_m{}^i \vT^k{}_{jm} + \vS_m{}^i \vT'^k{}_{jm} \bigr) \\
& \quad + \smallsum_m \wt{m}{j} \bigl( (2 \va'^m-2 \va'^j) \vS_m{}^j \vT^k{}_{mi} + \vS'_m{}^j \vT^k{}_{mi} + \vS_m{}^j \vT'^k{}_{mi} \bigr) \\
& \quad + \smallsum_m \wt{k}{m} \bigl( (2 \va'^k-2 \va'^m) \vS_k{}^m \vT^m{}_{ij} + \vS'_k{}^m \vT^m{}_{ij} + \vS_k{}^m \vT'^m{}_{ij} \bigr) .
\endaligned
\ee
The linearized metric exponent and velocity evolution operators are
\be
\aligned
\dAscr^i & = \Nbf(\va'^i)-\vb'^i,
\\
\dBscr^i & = \Nbf(\vb'^i) \\
& \quad - 2 \smallsum_{A\in\Acal} C_A^2 e^{-2 \,w_A\cdot\va} (-2 \,w_A\cdot\va' + 2C_A'/C_A) w_A^i \\
& \quad - \smallsum_k \delta_{k\neq i} \wtot{k}{} \ve_k ( \ve_k(\va'^i) - \vT'^i{}_{ik} ) \\
& \quad + \wtot{i}{} \Bigl( \ve_i \ve_i\bigl(\va'^i-2 \vaptot\bigr) + \ve_i(\vT'_i) \Bigr) + \lin^2_{2;1} .
\endaligned
\ee
The wall term in the preceding formula is understood by expanding the product $C_A^2(2C_A'/C_A)= 2C_AC_A'$, including at $C_A=0$.
Finally, the linearized shear evolution operator is
\be
\aligned
\dSscr_i{}^j
= \Nbf(\vS'_i{}^j)
& - \delta_{1<i<j} \wt{i-1}{i} \bigl( 2(\va'^{i-1}- \va'^i) \vS_{i-1}{}^i \vS_{i-1}{}^j + \vS'_{i-1}{}^i \vS_{i-1}{}^j + \vS_{i-1}{}^i \vS'_{i-1}{}^j \bigr) \\
& + \delta_{i<j<n} \wt{j}{j+1} \bigl( 2(\va'^j- \va'^{j+1}) \vS_i{}^{j+1} \vS_j{}^{j+1} + \vS'_i{}^{j+1} \vS_j{}^{j+1} + \vS_i{}^{j+1} \vS'_j{}^{j+1} \bigr) \\
& + \Bigl( - \delta_{i1} \delta_{2 \leq j} \vT^j{}_{(n-1)n} + \delta_{jn} \delta_{i\leq n-2} \vT^1{}_{(n-1)i} + \delta_{j(n-1)} \delta_{i\leq n-2} \vT^1{}_{in} \Bigr) \\
& \quad \times \Bigl( (2 \va'^{n-1}+2 \va'^n-2 \va'^1-2 \vaptot) \vT^1{}_{(n-1)n} + \vT'^1{}_{(n-1)n} \Bigr) \wtot{n-1,n}{1} \\
& + \Bigl( - \delta_{i1} \delta_{2 \leq j} \vT'^j{}_{(n-1)n} + \delta_{jn} \delta_{i\leq n-2} \vT'^1{}_{(n-1)i} + \delta_{j(n-1)} \delta_{i\leq n-2} \vT'^1{}_{in} \Bigr) \vT^1{}_{(n-1)n} \wtot{n-1,n}{1} \\
& + \delta_{i1} \delta_{j(n-1)} \bigl(\ve'_n + \vT'_n \bigr) \bigl(\wtot{n-1,n}{1} \vT^1{}_{(n-1)n} \bigr) \\
& + \delta_{i1} \delta_{j(n-1)} \bigl(\ve_n + \vT_n \bigr) \bigl(\wtot{n-1,n}{1}(2 \va'^{n-1}+2 \va'^n-2 \va'^1-2 \vaptot)\vT^1{}_{(n-1)n} \bigr) \\
& - \delta_{i1} \delta_{jn} \bigl(\ve'_{n-1} + \vT'_{n-1} \bigr) \bigl(\wtot{n-1,n}{1} \vT^1{}_{(n-1)n} \bigr) \\
& - \delta_{i1} \delta_{jn} \bigl(\ve_{n-1} + \vT_{n-1} \bigr) \bigl(\wtot{n-1,n}{1}(2 \va'^{n-1}+2 \va'^n-2 \va'^1-2 \vaptot)\vT^1{}_{(n-1)n} \bigr) \\
& + \delta_{i1} \wtot{n-1,n}{1} \vT'^1{}_{(n-1)n} \bigl(\delta_{j(n-1)} \ve_n- \delta_{jn} \ve_{n-1} \bigr)(2 \va^{n-1}+2 \va^n-2 \va^1-2 \vatot) \\
& + \delta_{i<j} \smallsum_k \delta_{k\not\in\{i,j\}} \Bigl( \wtot{k}{} \ve_k(\vT'^j{}_{ik}) + \wtot{j,k}{i} (\ve_k+ \vT_k)(\vT'^i{}_{jk}) \Bigr) \\
& + 2 \delta_{i<j} \wtot{j}{} \Bigl( \ve_j\ve_i(-2 \vaptot+2 \va'^j) + \ve_j\bigl(\vT'_i- \vT'^j{}_{ji} \bigr) \Bigr)_{\sym(i,j)}
+ \lin^2_{2;1} .
\endaligned
\ee

\

\section{Projection onto the Einstein constraints and Gevrey estimates}
\label{app:projection}

\subsection{The elliptic inverse and the local projection}
\label{app:projection-nonlinear}
\label{app:projection-inverse}

We prove the projection estimates of~\autoref{sec:projection} and compare the spectral and coordinate Gevrey norms used for the initial data.

\begin{proof}[Proof of~\autoref{lem:projection-inverse}]
\bse
{\bf 1.} \emph{Coercivity of the adjoint.} The principal part of the scalar-curvature adjoint is $\nabla^2u-(\Delta u) g_{\rm proj}$, and the second tensor component of $P^*$ has principal part $- \operatorname{sym} \nabla V+(\operatorname{div}V) g_{\rm proj}$. Here $\operatorname{sym} \nabla V$ denotes the symmetrized covariant derivative. The first tensor component also contains terms linear in $\nabla V$, with coefficients determined by $q_{\rm proj}$. The remaining terms in the second component are of order zero in $u,V$. The trace reversal on symmetric tensors is invertible for $n>1$. Korn's inequality, followed by the estimate on the Hessian of $u$ obtained from the first tensor component, yields
\be
\|u\|_{H^2}+ \|V\|_{H^1} \leq C\bigl(\|P^*(u,V) \|_{L^2}+ \|u\|_{L^2}+ \|V\|_{L^2} \bigr).
\ee
Lower-order derivatives of $u$ are absorbed by interpolation. This estimate holds on the closed manifold or on $H^2_0(D) \times H^1_0(D;TD)$ in the boundary case.

On a closed manifold, compactness removes the two lower-order terms on the orthogonal complement of the kernel. The same compactness argument applies on a domain once the kernel is shown to vanish.
Boundary regularity in Step~{\bf 2} uses only the estimate with lower-order terms, and gives smoothness of kernel elements. For $P^*(u,V)=0$, varying $\vK$ in~\eqref{eq:projection-ADM-constraints} gives
\be
 -\operatorname{sym}\nabla V+(\operatorname{div}V)g
       +2u\big((\operatorname{tr}_g\vK)g-\vK\big)=0,\qquad
 \operatorname{sym}\nabla V=-2u\vK.
\ee
Here we evaluate all coefficients at the reference pair and use the trace to obtain the second equality. In the first tensor component trace reversal expresses $\nabla^2 u$ linearly in $u,du,V,\nabla V$. Writing $E=\operatorname{sym}\nabla V$, the combination $\nabla_iE_{jk}+\nabla_jE_{ik}-\nabla_kE_{ij}$ equals $\nabla_i\nabla_jV_k$ up to curvature times $V$. We thus have a closed linear first-order system for these four fields. The traces give $u=du=V=0$ and all tangential derivatives of $V$ vanish. The mixed and normal entries of $E=0$ give the remaining derivatives there. Uniqueness along curves in connected $D$ gives zero everywhere, without using the vacuum equations. Hence on the indicated space
\bel{eq:projection-coercive}
\|u\|_{H^2}+ \|V\|_{H^1} \leq C\|P^*(u,V) \|_{L^2}.
\ee

\vskip.2cm
\noindent{\bf 2.} \emph{Elliptic regularity.} Assign orders $d_0=2$ to $u$ and $d_i=1$ to the components of $V$. The principal symbol of $P^*$ includes the terms of order one in $V$ in the first tensor component. It is injective at nonzero real covectors. The second component first forces the vector amplitude to vanish, then the first forces the scalar amplitude to vanish. The principal symbol of $A=PP^*$ is the positive Gram matrix, with entry orders $d_i+d_j$. In the usual nonpositive convention for equation indices we use $s_i=d_i-2$ and $t_j=d_j+2$.

At a boundary point, the assumed homogeneous conditions $u= \del_\nu u=V=0$ complement this variational system. In fact the frozen principal variational identity on a half-line, applied to a decaying mode at nonzero tangential frequency with these homogeneous traces, has no boundary term and forces the squared principal adjoint norm to vanish. The symmetric-gradient equation forces the vector mode to vanish by the normal and then the mixed components, using decay at infinity. The Hessian equation then forces the scalar mode to vanish. The number of scalar boundary conditions is $2 +n$, half the total normal order $4+2n$. The principal determinant has no real normal roots, with conjugate pairs of nonreal roots. With regularity index $m-2$ and homogeneous traces, the mixed estimates of~\cite[Theorems~10.5 and~10.6]{AgmonDouglisNirenberg} give
\be
\|u\|_{H^{m+2}}+ \|V\|_{H^{m+1}} \leq C_m\bigl(\|A(u,V)_1\|_{H^{m-2}}+ \|A(u,V)_2 \|_{H^{m-1}}+ \|u\|_{H^2}+ \|V\|_{H^1} \bigr).
\ee
For clarity, we justify the passage from weak to strong regularity. With smooth sources, tangential difference quotients in a flattened chart preserve the zero traces. Testing the localized variational equation by the backward difference of the cutoff squared times the forward difference gives the bound of Step~{\bf 1} for that forward difference. Derivatives on the cutoff lower the order on one factor, and differences of coefficients are bounded by their first derivatives. Cauchy's inequality absorbs the terms with the highest derivatives, leaving the original $H^2\times H^1$ norm and the differentiated source. Iteration on smaller charts gives every tangential derivative in $H^2\times H^1$. For the normal direction, set $Z=(\del_\nu^2u,\del_\nu V)$ in boundary normal coordinates. In divergence form the terms of highest normal order in equation $i$ are $\del_\nu^{d_i}(MZ)_i$ for an invertible normal symbol $M$ (up to signs). All other terms have fewer outer normal derivatives or fewer inner normal derivatives. Thus $\del_\nu^{d_i}(MZ)_i$ is a sum of at most $d_i-1$ normal derivatives of $L^2$ functions. Integrating in the normal variable gains one derivative of $Z$, also after tangential differentiation. Iteration proves smoothness. The interior argument uses difference quotients in all directions.

By~\eqref{eq:projection-coercive}, Lax--Milgram for $\langle P^*w,P^*\widetilde w\rangle_{L^2}$ gives a unique weak solution. Approximation of the source by smooth sources and the preceding estimate give convergence in $H^{m+2}\times H^{m+1}$. On a closed manifold the same proof applies to sources and unknowns orthogonal to the kernel. In the invertible case this gives $\mathcal R=P^*A^{-1}$.
\ese
\end{proof}

\begin{proof}[Proof of~\autoref{thm:compact-seed-projection}]
We solve $\Phi(q_{\rm seed}+\mathcal R y)=0$ for $y\in\mathcal Y^m$. At $(q_{\rm proj},0)$ the derivative in $y$ is $P\mathcal R=I$, so the analytic implicit function theorem gives a unique small correction depending analytically on the seed. Sobolev embedding preserves positive definiteness on a sufficiently small ball.

For a quantitative bound in $\mathcal X^m$, put $M=\|\mathcal R\|$ and let $L$ bound $\|D^2\Phi\|$ on a ball of radius $d$ about $q_{\rm proj}$ with $MLd\leq1/2$. Suppose the seed lies in the concentric ball of radius $d/2$ and $\varepsilon=\|\Phi(q_{\rm seed})\|_{\mathcal Y^m}\leq d/(4M)$. For $\|y\|_{\mathcal Y^m}\leq2\varepsilon$ the corrected pair stays in the original ball. Hence $y\mapsto y-\Phi(q_{\rm seed}+\mathcal R y)$ has derivative of norm at most $MLd$ and maps this closed $y$-ball into itself. Its fixed point gives~\eqref{eq:projection-error} with $C_m=2M$.

For exact seeds, uniqueness gives $y=0$. Differentiation at $q_{\rm proj}$ yields $Dy=-P$, hence $D\operatorname{Sol}=I-\mathcal R P$. The splitting $\mathcal X^m=\ker P\oplus\mathcal R\mathcal Y^m$ and uniqueness give~\eqref{eq:projection-chart} with $f(z)=y(q_{\rm proj}+z)$. Since $Df(0)=0$, Taylor’s formula gives the quadratic bound.
\end{proof}

\subsection{Gevrey regularity and the size of the correction}
\label{app:projection-defect}
\label{app:projection-Gevrey}

\begin{proof}[Proof of~\autoref{prop:projection-Gevrey}]
\bse
We write the projected solution as $q=q_{\rm seed}+P^*w$, where $w$ is the unique small auxiliary field in $\mathcal V^m_{\rm bc}$ and satisfies
\be
\Phi(q_{\rm seed}+P^*w) =F.
\ee
Here $F=0$ for vacuum data. The differential in $w$ remains invertible by~\autoref{lem:projection-inverse} and smallness of the correction and the seed perturbation.

On an interior coordinate ball we set $\varphi_a(x)=x+\chi(x)a$ for small $a\in\RR^n$, with a compactly supported Gevrey-$s$ cutoff equal to one on a smaller ball. Such a cutoff exists since $s>1$. We extend $\varphi_a$ by the identity. Pulling back the seed, reference pair, source and auxiliary field preserves the equation by naturality of the constraints and the reference adjoint. The diffeomorphism is the identity near the boundary, so the space of auxiliary fields is unchanged. The coefficients of the adjoint are pulled back as well. Commutation with the original variable-coefficient operator is unnecessary.

The equation depends analytically on these fields in the stated Sobolev spaces, using $H^{m+4}$ for the reference pair, by the product estimates and analytic inversion of positive metrics. The pulled-back data have parameter derivatives bounded by $CB^j(j!)^s$ by differentiating the translation and its tensor factors in coordinates. A fixed shift $k$ of the differentiation order costs at most an exponential in $j$, since $(j+k)!/j!\leq C_k^{j+1}$. For the analytic implicit map, the degree-$k$ Taylor coefficient of the composition along any unit direction is therefore bounded by the sum over $1\leq l\leq k$ of
\be
C_0 B_0^l C^l B^k
\sum_{j_1+ \dots+j_l=k,\ j_i\geq1} \prod_{i=1}^l(j_i!)^{s-1}.
\ee
Indeed the Taylor denominator cancels the factorial of the analytic derivative. Since $\prod_i j_i!\leq k!$ and there are $2^{k-1}$ ordered compositions, the derivatives are bounded by $C_1B_1^k(k!)^s$, including the exponential cost of polarization. These constants are uniform on a smaller Sobolev neighborhood and bounded Gevrey sets of data.

By uniqueness the implicit solution is $\varphi_a^*w$, which on the smaller ball is translation of $w$. Parameter derivatives there give spatial derivatives, in distributions first. Applying $P^*$ increases the order of differentiation by a fixed amount, which we absorb by decreasing the radius. A finite cover gives the result on compact interior sets and on the whole manifold in the closed case.
\ese
\end{proof}

\begin{proof}[Proof of~\autoref{prop:projection-Gevrey-defect}]
\bse
Write $b=q_{\rm seed}$, $d= \Phi(b)-F$, and denote by $W(b,c,F)$ the auxiliary field defined by the analytic implicit equation $\Phi(b+P_c^*W) =F$, with $c$ the reference in the adjoint. As in Proposition~\ref{prop:projection-Gevrey}, the implicit map is analytic on a fixed neighborhood in the relevant Sobolev spaces. We may equivalently use the independent variable $d$ in place of $F$, setting $F=\Phi(b)-d$. In this neighborhood $W(b,c,\Phi(b)) =0$. Shrinking it once, the segment of sources $F_\theta= \Phi(b) - \theta d$, $0\leq \theta\leq1$, lies in its domain. Consequently, we obtain
\be
W(b,c,F) =- \int_0^1 D_F W(b,c,F_\theta)[d]\,d\theta.
\ee
The identity holds also after pullback by the local translations $\varphi_a$ used in the proof of Proposition~\ref{prop:projection-Gevrey}. The pullbacks of $b,c,F_\theta$ have uniform parameter Gevrey bounds at a common radius, uniformly in $\theta$. The pullback of $d$ satisfies, for each derivative of order $k$ in the parameter, the fixed Sobolev estimate
\be
\|D_a^k(\varphi_a^*d) \|_{\mathcal Y^m}
\leq C B^k(k!)^s\|d\|_{s,r_1;D}.
\ee
The fixed Sobolev shift is absorbed by reducing the radius. The preceding composition argument applies to $D_FW$ in operator norm. In the Leibniz formula we use $\binom{k}{l}(l!)^s((k-l)!)^s\leq(k!)^s$ and absorb the number of terms and polarization in $B^k$. This keeps the factor $\|d\|_{s,r_1;D}$ in the estimate for the integral. Applying $P_c^*$ on the smaller charts and summing at a smaller radius over a finite cover of $D'$ proves~\eqref{eq:projection-Gevrey-defect}.
\ese
\end{proof}

\subsection{Gevrey extension and projection on domains with boundary}
\label{app:projection-boundary}
\label{app:projection-extension}

\begin{proof}[Proof of~\autoref{lem:projection-Gevrey-extension}]
First, each individual $f\in\mathcal D_{s,r}(D)$ admits a Gevrey-$s$ extension. In boundary coordinates its derivatives satisfy the Gevrey Whitney jet estimates on compact half-balls. The Taylor formula along segments gives the corresponding remainder estimates from the sup-norm derivative bounds (one first decreases the radius to pass from $L^2$ to sup norms). The Gevrey sequence $(j!)^s$ for $s>1$ satisfies the strong non-quasianalyticity and moderate-growth conditions of the Whitney extension theorem of Bruna~\cite{Bruna}. Indeed $\sum_{j\geq k+1}j^{-s}\leq C_s(k+1)^{1-s}$ and $(k+l)!\leq 2^{k+l}k!\,l!$. Applying this theorem componentwise and using a finite Gevrey partition of unity gives an extension to $D_1$. This step does not presume a continuous linear extension of the full Roumieu class.

Put $H=\mathcal D_{s,r}(D)$ and $H_j=\mathcal D_{s,1/j}(D_1)$. For restriction $R_D$ and integers $j,l\geq1$ let
\be
C_{j,l} = \{R_D v\in H:\ v\in H_j,\ \|v\|_{H_j} \leq l\}.
\ee
These convex symmetric sets cover $H$. They are closed since a bounded sequence of extensions in $H_j$ has a weakly convergent subsequence whose limit restricts to the prescribed limit in $L^2(D)$. We only need continuity into $L^2(D)$, since restriction need not preserve the larger input radius. By Baire one set has interior. Taking half the difference of two points in an interior ball shows by symmetry and convexity that some $C_{j,l}$ contains a ball of radius $d>0$ about zero.

For this $j$ the kernel of restriction into $L^2(D)$ is closed in $H_j$. Each $f\in H$ has a unique extension orthogonal to the kernel, of norm at most $(2l/d)\|f\|_H$ by scaling and orthogonal projection. Uniqueness gives linearity, proving~\eqref{eq:projection-extension}.
\end{proof}

\begin{proof}[Proof of~\autoref{thm:projection-Gevrey-boundary}]
Choose $r$ so that the reference data have finite norm. Let $E_0$ be the extension operator in~\eqref{eq:projection-extension} for pairs of symmetric tensors at radius $r$. Analyticity of the constraint expressions, the Gevrey product estimates and a finite shift in the order of differentiation give the following bound at some radius $0<r_2<r$
\be
\|\Phi(q_{\rm seed}) \|_{s,r_2;D} \leq C\|q_{\rm seed}-q_{\rm proj} \|_{s,r;D}.
\ee
Indeed we integrate the differential of $\Phi$ along the segment from $q_{\rm proj}$ to $q_{\rm seed}$ and use the uniform product and inversion bounds on a small ball. For fixed $r$ the map into the space at sufficiently small $r_2$ is analytic. Indeed the metric inverse has a convergent Neumann series about the reference inverse in the coordinate Gevrey algebra with a fixed Sobolev shift above $n/2$. We absorb this shift and the two derivatives of~\eqref{eq:projection-ADM-constraints} by decreasing the radius. Let $E_1$ extend the scalar and one-form residuals at radius $r_2$ by~\autoref{lem:projection-Gevrey-extension}.

Define the ambient seed $b$ and the prescribed source $F$ by
\bel{eq:projection-boundary-source}
\aligned
b&= \overline q+E_0(q_{\rm seed}-q_{\rm proj}),
\qquad
F= \Phi(b)-E_1\Phi(q_{\rm seed}).
\endaligned
\ee
Both data are Gevrey on $D_1$, with $b|_D=q_{\rm seed}$ and $F|_D=0$. By continuity at a smaller radius they are close to $(\overline q,\Phi(\overline q))$ in the required Sobolev norms. Since~\autoref{lem:projection-inverse} applies also to a non-vacuum collar, the prescribed-source construction of~\autoref{cor:projection-prescribed} gives $Q=b+P_{\overline q}^*w$ with $\Phi(Q)=F$. By~\autoref{prop:projection-Gevrey}, $Q$ has uniform Gevrey bounds on $D\Subset\operatorname{int}D_1$. Thus $\operatorname{Sol}_r(q_{\rm seed})=Q|_D$ solves the vacuum constraints. It fixes exact seeds since then $F=\Phi(b)$ and uniqueness gives $w=0$.

The correction satisfies in particular
\bse
\be
\|\operatorname{Sol}_r(q_{\rm seed})-q_{\rm seed} \|_{\mathcal X^m(D)}
\leq C\|E_1\Phi(q_{\rm seed}) \|_{\mathcal Y^m(D_1)}
\leq C'\|\Phi(q_{\rm seed}) \|_{s,r_2;D}.
\ee
Applying Proposition~\ref{prop:projection-Gevrey-defect} on the enlarged domain, with $D'=D$ and defect $E_1\Phi(q_{\rm seed})$, and using the bounded extension at its fixed radius, strengthens this to
\bel{eq:projection-boundary-Gevrey-defect}
\|\operatorname{Sol}_r(q_{\rm seed})-q_{\rm seed} \|_{s,r_*;D}
\leq C\|\Phi(q_{\rm seed}) \|_{s,r_2;D}.
\ee
\ese
For a tangent seed $q_{\rm proj}+\tau z$, Taylor’s formula and the product estimates give a defect of order $\tau^2$ and hence the same bound for the correction. The two bounded extensions, the analytic constraint map at the smaller radius and~\autoref{cor:projection-prescribed} give analyticity from the input Gevrey ball into $\mathcal X^m(D)$ after restriction. Differentiating the identity on exact curves proves the assertion on tangents. Uniform Gevrey bounds then give convergence at each fixed order by interpolation and, at any strictly smaller radius, a uniform geometric bound on the tail. This proves continuity in the stated Gevrey norm.
\end{proof}

\subsection{Regular projection centers and Killing initial data}
\label{app:projection-kid-examples}
\label{app:projection-regular-center}

\paragraph{Approximation by regular data.}
\begin{proof}[Proof of~\autoref{prop:projection-regular-center}]
Using a finite Gevrey partition of unity and convolution with Gevrey mollifiers, we approximate $q_0$ in $H^{m+4}$ by a Gevrey pair $b_0$ with positive metric. Write $P_0=D\Phi(q_0)$ and $P_b=D\Phi(b_0)$. The pair $b_0$ need not solve the constraints. To justify inversion at finite regularity, the estimate with lower-order terms in~\autoref{app:projection-inverse} holds at $q_0$ by Korn's inequality and trace reversal. Compactness and the trivial weak kernel give coercivity, uniformly also for smooth approximations close in $\mathcal X^{m+4}$. In the interior difference quotient proof on the closed manifold we differentiate the form through order $m$. In the commutator each differentiated coefficient leaves at most $m-1$ derivatives on $(\nabla^2u,\nabla V)$, controlled inductively. Sobolev multiplication bounds the products in $L^2$ since the coefficients of $P_0^*$ belong to $H^{m+2}$ and $m>n/2+2$. Integrating up to two derivatives onto the scalar test function and one onto the vector test function uses only $\mathcal Y^m$ for the source. Thus smooth approximations have a uniform inverse estimate. Weak compactness and uniqueness give the isomorphism for $P_0P_0^*$ at the limit. Since $P_b^*\to P_0^*$ in operator norm from $\mathcal V^m$ to $\mathcal X^m$, $P_0P_b^*$ is invertible for $b_0$ sufficiently close to $q_0$. We fix such a $b_0$ and apply the implicit function theorem to $\Phi(q_{\rm seed}+P_b^*w)=0$ at $(q_0,0)$. As in~\autoref{thm:compact-seed-projection}, this yields the projection and~\eqref{eq:projection-error}. The local translations in the proof of~\autoref{prop:projection-Gevrey} act only on $b_0$, the seed and the auxiliary field, so no Gevrey bound on $q_0$ is needed. Projecting Gevrey seeds converging to $q_0$ in $H^m$ gives exact Gevrey data converging in $H^m$. For a bounded right inverse $R_0$ of $P_0$, the map $D\Phi(q)R_0$ stays invertible by a Neumann series for $q$ close in $\mathcal X^m$. The exact approximations therefore have no Killing initial data.
\end{proof}

\paragraph{Killing initial data on the Kasner torus.}
For the initial pair in~\autoref{thm:projection-kasner}, $\operatorname{tr}_g\vK$ is spatially constant. For a Killing initial datum $(u,V)$, the trace equation and the vacuum constraint therefore give
\be
(- \Delta_g+ |\vK|_g^2)u=0.
\ee
Integration against $u$ gives $u=0$ since $\vK\not\equiv0$. The remaining equations are $\mathcal L_Vg=\mathcal L_V\vK=0$. Every periodic Killing field of the flat metric is constant by Fourier expansion, and every translation preserves $\vK$. Thus the kernel consists precisely of translations. In particular $\Pi$ has rank $n$ and has no scalar component.

\begin{proof}[Proof of~\autoref{thm:projection-kasner}]
We use the splitting $I=Q+\Pi$ of~\autoref{subsec:projection-kasner}, where $\Pi$ extracts the constant part of the momentum residual.
\bse
\noindent{\bf 1.} \emph{Construction of the family.}
We use the tensor density $\pi^{ij} \coloneqq\sqrt{\det g} \,(\vK^{ij}-(\operatorname{tr}_g\vK)g^{ij})$ as the second coordinate on pairs. This analytic change of coordinates is invertible by trace reversal and positivity of the volume density, with locally equivalent Sobolev norms for the two descriptions. For each $a$ choose distinct indices $i_a,j_a$ different from $a$. Let $z$ have zero metric variation and density variation $p$ given by summing the modes
\be
 p_a^{i_a j_a}=p_a^{j_a i_a}= \cos x^a,
\ee
all unlisted components of each mode being zero. Let $v_a$ have zero density variation and metric variation $h_a$ with only $(h_a)_{i_a j_a}=(h_a)_{j_a i_a}= \sin x^a$ nonzero. We regard $z,v_a$ as tangent vectors in the original coordinates. All belong to $\ker P_\star$. Indeed the algebraic scalar variation is zero by diagonality and the curvature variation vanishes by transversality and zero trace. The linearized momentum equation is $\del_i p^{ij}+ \delta\Gamma^j_{ik} \pi_\star^{ik}=0$. The divergence vanishes for each density mode, and every $\delta\Gamma^j_{ii}$ vanishes for the metric modes since $(h_a)_{ii}=0$ and the two tensor indices differ from the frequency index. Thus the contraction with the diagonal $\pi_\star$ is zero, also for $n=3$.

We apply Proposition~\ref{prop:projection-kid} at order $m+4$ to the seed $q_\star+ \epsilon z$, using the original tensor coordinates. Write the analytic correction as $P_\star^*w(\epsilon)$ with $w(0)=0$ and $w(\epsilon)\perp\mathcal K$. Differentiation gives
\be
 QP_\star P_\star^* w'(0)=-QP_\star z=0.
\ee
Invertibility on the complement gives $w'(0)=0$, hence $q_\epsilon=q_\star+ \epsilon z+O(\epsilon^2)$ in $\mathcal X^{m+4}$ for the corrected pair. In particular $\|q_\epsilon-q_\star\|_{\mathcal X^{m+4}}\simeq|\epsilon|$ since $z\ne0$. The inversion $x\mapsto-x$ preserves the seed, the background and the orthogonal splitting, since the cosine modes are even and the density uses the absolute Jacobian. Uniqueness makes the corrected data invariant under inversion. Their remaining constraint residual is a constant one-form invariant under inversion, hence zero. Thus $q_\epsilon$ is an exact vacuum pair. Translating the seed by any small vector $y$ gives an analytic function of $(\epsilon,y)$ in $\mathcal X^{m+4}$, as $z$ is a trigonometric polynomial. By translation invariance and uniqueness the corrected pair is the translate of $q_\epsilon$. Consequently the translates of $(q_\epsilon-q_\star)/\epsilon$ extend analytically to $\epsilon=0$ in this space, with uniform factorial bounds for derivatives in $y$.

\ese
\bse
\vskip.2cm
\noindent{\bf 2.} \emph{The missing momentum components.}
For the constant translation field $\del_b$ we pair the divergence of $\vK-(\operatorname{tr}_g\vK)g$ with $\del_b$. The symmetric gradient is $\frac12\mathcal L_{\del_b}g$, so integration by parts gives
\be
 \int_\Mcal \mathscr J_{\rm ADM}(g,\vK)(\del_b) \,d\vol_g
 =-\frac12 \int_\Mcal\pi^{ij} \del_b g_{ij} \,dx .
\ee
We differentiate in the two directions $z,v_a$. Variations of the volume on the left disappear since the constraints and both first variations vanish. On the right the term involving the mixed metric variation integrates to zero against the constant background density. Thus we obtain
\be
 \int_\Mcal D^2 \mathscr J_{\rm ADM}(q_\star)[z,v_a](\del_b) \,d\vol_{g_\star}
 =-\frac12 \int_\Mcal p^{ij} \del_b(h_a)_{ij} \,dx
 =-\delta_{ab} \int_\Mcal\cos^2 x^a\,dx .
\ee
The two symmetric entries cancel the factor $1/2$. The second derivative of the change of variables contributes only through $P_\star$, killed by $\Pi$. Orthogonality of distinct frequencies gives the last identity even when two modes use the same tensor entries. Hence $\Pi D^2 \Phi(q_\star)[z,\cdot]$ maps $\ker P_\star$ onto $\mathcal K$.

\ese
\bse
\vskip.2cm
\noindent{\bf 3.} \emph{The rescaled right inverse.}
On the source space we put $D_\epsilon\coloneqq Q+ \epsilon^{-1} \Pi$ and $J_\epsilon\coloneqq D_\epsilon P_{q_\epsilon}$. Since $\Pi P_\star=0$, this family extends analytically at zero with
\be
 J_0=P_\star+ \Pi D^2 \Phi(q_\star)[z,\cdot].
\ee
It is onto at zero. We first solve the $Q$ component using the inverse on the orthogonal complement, then add a combination of the $v_a$ to solve the $\Pi$ component. As $D_\epsilon$ is self-adjoint in the fixed source product, the formal adjoint $J_\epsilon^\dagger=T_{q_\epsilon}D_\epsilon$ in the scalar products of~\autoref{subsec:projection-kasner} also extends analytically from $\mathcal V^m$ to $\mathcal X^m$, since $T_{q_\star} \Pi=0$. Writing $J_0=P_\star+H$, the correction $H$ has constant range and smooth integral kernels by integration by parts. The terms $HP_\star^*$, $P_\star H^\dagger$ and $HH^\dagger$ have finite rank. Thus $J_0J_0^\dagger$ has the same Fredholm index zero as $P_\star P_\star^*$ from $\mathcal V^m$ to $\mathcal Y^m$. In fact, if $J_0J_0^\dagger w=0$, taking the scalar product with $w$ gives $\|J_0^\dagger w\|_{L^2(g_\star)}^2=0$. Hence $w$ annihilates the range of $J_0$ and vanishes by surjectivity. Invertibility persists for small $\epsilon$, and we obtain the normalized right inverse
\be
 B_\epsilon\coloneqq J_\epsilon^\dagger(J_\epsilon J_\epsilon^\dagger)^{-1}
\ee
It is analytic and uniformly bounded near zero. For $\epsilon\ne0$, $D_\epsilon$ is invertible, so $\mathcal R_\epsilon=B_\epsilon D_\epsilon$ has exactly the range of $T_{q_\epsilon}$ and $P_{q_\epsilon}\mathcal R_\epsilon=I$. Thus there are no Killing initial data. This proves the upper bound in~\eqref{eq:KID-sharp}, while~\eqref{eq:KID-lower} and Step~{\bf 1} give the matching lower bound.

\ese
\bse
\vskip.2cm
\noindent{\bf 4.} \emph{The nonlinear equation.}
We write $b=q_\epsilon+ \epsilon u$. For $v$ near zero in $\mathcal X^m$ we set
\be
 F_\epsilon(v)\coloneqq\epsilon^{-1}D_\epsilon\Phi(q_\epsilon+ \epsilon v)
 =J_\epsilon v+(\epsilon Q+ \Pi)
 \int_0^1(1-\theta)D^2 \Phi(q_\epsilon+ \theta\epsilon v)[v,v]\,d\theta.
\ee
This map extends analytically to zero and vanishes at $v=0$. We solve $F_\epsilon(u+B_\epsilon y)=0$ for $y\in\mathcal Y^m$. The differential in $y$ at $(u,y)=(0,0)$ is the identity for all small $\epsilon$, including zero. The analytic implicit function theorem at $\epsilon=0$ gives a common ball $\|u\|_{\mathcal X^m}<c$. After shrinking this ball and the parameter interval, the differential in $y$ differs from the identity by at most $1/2$ throughout the segment from zero to the solution. Hence we deduce
\be
 \|y\|_{\mathcal Y^m} \leq 2 \|F_\epsilon(u)\|_{\mathcal Y^m}
 \leq C\|u\|_{\mathcal X^m}.
\ee
We set $\operatorname{Sol}_\epsilon(b)\coloneqq b+ \epsilon B_\epsilon y$. If $\Phi(b)=0$, uniqueness gives $y=0$. Otherwise the same estimate, together with the uniform bound on $B_\epsilon$, gives the first inequality in~\eqref{eq:KID-correction} by the triangle inequality. The norm of $D_\epsilon\Phi(b)$ is uniformly equivalent to the weighted sum in that estimate. Indeed both $Q$ and $\Pi$ are bounded and $\|D_\epsilon\Phi(b)\|_{\mathcal Y^m}=|\epsilon|\,\|F_\epsilon(u)\|_{\mathcal Y^m} \leq C\|b-q_\epsilon\|_{\mathcal X^m}$.

\vskip.2cm
\noindent{\bf 5.} \emph{Uniform Gevrey radius.}
Let $\mathcal T_a$ denote translation by $a$ on the torus. The projections $Q,\Pi$ commute with translations. Replacing $q_\epsilon$ throughout by $\mathcal T_a q_\epsilon$ gives operators $J_{\epsilon,a}$, $J_{\epsilon,a}^\dagger$ and $B_{\epsilon,a}$ analytic in $(\epsilon,a)$ across $\epsilon=0$ by the analyticity of the translated coefficients and the same vanishing identities. In particular $B_{\epsilon,a}= \mathcal T_a B_\epsilon\mathcal T_{-a}$, by the formula for the right inverse. It is the translated coefficients that depend analytically on the parameters. We never differentiate translation in operator norm. By Step~{\bf 1}, $\mathcal T_a q_\epsilon-q_\star$ is jointly analytic and vanishes at $\epsilon=0$ for every $a$, so division by $\epsilon$ is regular. Denote by $Y(\epsilon,a,v)$ the analytic implicit solution for the translated center and normalized input $v$. On a common smaller neighborhood the map
\be
 (\epsilon,a,v)\longmapsto
 \frac{\mathcal T_a q_\epsilon-q_\star}{\epsilon}+v+B_{\epsilon,a}Y(\epsilon,a,v)
\ee
is analytic with a removable singularity at zero. At $v= \mathcal T_a u$ it equals $\mathcal T_a(\operatorname{Sol}_\epsilon(b)-q_\star)/\epsilon$ by uniqueness. We may use translation-invariant Sobolev norms and take $c$ small enough to stay inside that neighborhood.

By the local-coordinate Gevrey norm~\eqref{eq:projection-Gnorm}, the derivatives of order $k$ of $a\mapsto\mathcal T_a u$ in $\mathcal X^m$ are bounded by $C_r M A_r^k(k!)^s$, absorbing the fixed shift $m$ in the exponential. The analytic map above has uniform analytic derivative bounds on a smaller ball by its convergent power series. The composition estimate in~\autoref{app:projection-Gevrey} gives the same Gevrey bounds with new uniform constants for the normalized output. Derivatives in $a$ at zero are spatial derivatives. There are at most $n^k$ ordered derivatives of order $k$, absorbed by choosing $r_*$ small in terms of the fixed $m,s,r,M$ and the reference family. Summing at this smaller radius in~\eqref{eq:projection-Gnorm}, also for the normalized center, proves~\eqref{eq:KID-gevrey}.
\ese
\end{proof}

\subsection{Spectral and coordinate Gevrey norms}
\label{app:projection-derivative-to-spectral}
\label{app:projection-flat-Gevrey}

\begin{proposition}[From spectral to coordinate Gevrey norms]\label{prop:projection-gevrey-metric}
Let $s>1$ and let $\widehat{\Mcal}$ be a closed Gevrey-$s$ manifold with a Gevrey-$s$ Riemannian metric $\gref$. Let $L_{\mathrm B}$ be the nonnegative Bochner Laplacian on symmetric covariant two-tensors. Given $\rho>0$ and a fixed finite Gevrey-$s$ coordinate cover as in~\eqref{eq:projection-Gnorm}, there exist $r>0$ and $C>0$, independent of $X$, such that
\be
\|X\|_{s,r;\widehat{\Mcal}} \leq C\|X\|_{\Gcal_{s,\rho}(L_{\mathrm B})}.
\ee
The same estimate holds, with constants adapted to the cover, after restriction to a compact Gevrey-$s$ subdomain of $\widehat{\Mcal}$. One may choose $r$ by~\eqref{eq:gevrey-radius-general-metric} below. In particular the admissible radius is bounded below by $c\min(1,(\rho/s)^s)$, with $c>0$ depending only on $s$, the metric and the fixed coordinate covers.
\end{proposition}

\begin{proof}
\bse

\medskip\noindent\emph{Bounds for the iterates.} \enspace
Set $H_\rho= \Gcal_{s,\rho}(L_{\mathrm B})$. By spectral calculus, we find
\be
\|L_{\mathrm B}^jX\|_2
\leq \sup_{\lambda\geq0} \lambda^j e^{-\rho\lambda^{1/(2s)}} \|X\|_{H_\rho}
\leq (s/\rho)^{2sj}((2j)!)^s\|X\|_{H_\rho}.
\ee
Indeed, the maximum of $t^{2sj}e^{-\rho t}$ is $(2sj/(e\rho))^{2sj}$ for $j>0$. The estimate for $j=0$ follows directly. Ordinary elliptic regularity applied to all powers of $L_{\mathrm B}$ gives smoothness. The same factorial estimate, with an exponential factor $A^{j}$ for some $A>0$, holds with $L_{\mathrm B}+c$ in place of $L_{\mathrm B}$ for fixed $c\geq0$. To see this, expand $(L_{\mathrm B}+c)^j$ by the binomial theorem and bound each $(2i)!$ by $(2j)!$ for $i\leq j$.

\medskip\noindent\emph{Reduction to a scalar elliptic operator.} \enspace
On the unit tangent sphere bundle use the connection metric whose horizontal part is the lifted base metric and whose vertical part is the round metric of each unit sphere. In local Gevrey orthonormal frames this is a Gevrey-$s$ metric: the horizontal lifts are determined by the Levi--Civita connection, whose coefficients are Gevrey-$s$. Let $P$ be its nonnegative scalar Laplacian and put $F_Y(x,v)=Y_x(v,v)$ for a symmetric tensor $Y$. With $e_i$ a local orthonormal frame and $H_i$ its horizontal lifts, the horizontal contribution to $P$ is
\be
-\sum_i\bigl(H_i^2-(\nabla_{e_i}e_i)^{\mathrm h} \bigr).
\ee
Indeed, the volume disintegrates as base volume times round fiber measure. Horizontal parallel transport preserves the fiber measure, so the divergence of $H_i$ is the lift of $\operatorname{div}e_i$. This gives the displayed formula by integration by parts. The vertical contribution is the nonnegative spherical Laplacian. Along a horizontal curve the vector $v$ is parallel, so the horizontal contribution on $F_Y$ equals $F_{L_{\mathrm B}Y}$.

Write $X=X_0+X_{\mathrm{tr}}$, its trace-free and pure-trace parts with respect to $\gref$. These projections commute with $L_{\mathrm B}$ by metric compatibility, and are contractions in $H_\rho$. The functions $F_{X_{\mathrm{tr}}}$ are constant on each fiber. The functions $F_{X_0}$ restrict to spherical harmonics of degree two, since the associated homogeneous quadratic polynomials are harmonic. Their nonnegative spherical eigenvalue is $2n$. Hence we deduce
\be
P^j F_{X_{\mathrm{tr}}}=F_{L_{\mathrm B}^jX_{\mathrm{tr}}},\qquad
P^j F_{X_0}=F_{(L_{\mathrm B}+2n)^jX_0}.
\ee
The map $Y\mapsto F_Y$ is bounded in $L^2$, by $|Y_x(v,v)|\leq |Y_x|$ for unit $v$ and by the volume disintegration above. Both scalar functions therefore satisfy the order-two Gevrey bounds for the iterates of $P$.

\ese
\bse
\medskip\noindent\emph{Quantitative estimate for the scalar derivatives.} \enspace
Use product charts on the sphere bundle obtained from Gevrey orthonormal frames in the chosen base charts and from a fixed finite atlas of the round sphere. Let $W=B(y,r_W)$ be a coordinate ball, with $r_W\leq1$, compactly contained in such a chart. We use a smaller concentric ball $U=B(y,r_W-2\delta)$, where $0<\delta<r_W/3$. Choose the finitely many pairs $(U,W)$ to cover each product of a compact base subdomain with the sphere. The component norms in these coordinates and the volume norms are comparable on the larger balls. For either $u=F_{X_{\mathrm{tr}}}$ or $u=F_{X_0}$, the preceding estimates give
\be
\|P^j u\|_{L^2(W)}
\leq C_W h_\rho^{2j}((2j)!)^s\|X\|_{H_\rho},
\qquad h_\rho\coloneqq \bigl(1+2n+(s/\rho)^{2s} \bigr)^{1/2}.
\ee
Here the shift for the trace-free part is bounded by the binomial theorem and the constant $C_W$ is independent of $j$ and $\rho$.

Apply F\"urd\"os's local estimate (Proposition~3.3 for a single operator of order two and $M_m=(m!)^s$). Write $W[t]=B(y,r_W-\delta-t)$ and $\Theta_m=m(m!)^{(s-1)/m}$ for $m\geq1$. For $m=|\alpha|\geq1$ and $k= \lceil m/2 \rceil$, the estimate reads
\be
\|\del^\alpha u\|_{L^2(W[\Theta_m\epsilon])}
\leq A^{m+1} \epsilon^{-m}
\Bigl(\|u\|_{L^2(W)}+ \sum_{j=1}^k\epsilon^{2j-2} \|P^j u\|_{L^2(W)} \Bigr).
\ee
The constant $A\geq1$ is fixed by the local operator and chart before $\rho$ is chosen. More precisely, it is the constant in the induction (3.7) of that estimate. If the coordinate coefficients obey $\|\del^\gamma a_\beta\|_\infty\leq H^{|\gamma| +1}(|\gamma|!)^s$ with $H\geq1$, the commutator sum there is bounded, for $A\geq2H$, by $C_D C_{\mathrm{ell}}H^2/A$. Here $D= 2n-1$, $C_D$ is dimensional, and $C_{\mathrm{ell}}$ bounds the constants in the low-order interior elliptic estimates (3.1)--(3.2). The other terms in the induction bracket are bounded by $C_D C_{\mathrm{ell}}/A$. Thus we can choose $A$ as a sufficiently large dimensional multiple of $(1+C_{\mathrm{ell}})(1+H)^2$, including the base-step constant in $C_{\mathrm{ell}}$. These quantities are computed in the chosen sphere-bundle charts from the metric, its inverse and connection, the ellipticity bounds, and the coordinate neighborhoods.

Put $N= 2k$ and take $\epsilon= \delta/N^s$. Then $\Theta_m\epsilon\leq\delta$, so the estimate controls the norm on $U$. For $1\leq j\leq k$, use $((2j)!)^s\leq N^{2sj}$ to obtain
\be
\epsilon^{2j-2-m}h_\rho^{2j}((2j)!)^s
\leq \delta^{-m-2} N^{s(m+2)}h_\rho^N.
\ee
The term of order zero satisfies the same bound after multiplication by $\epsilon^{-m}$. Since $N\leq m+1$, we have $h_\rho^N\leq h_\rho^{m+1}$. Also $N^m\leq (2e)^m m!$, and $(k+1)N^{2s}$ is bounded by $C_s^m$ for some $C_s$ depending only on $s$. Enlarging $C_s$ to include $(2e)^s$, we obtain
\be
\|\del^\alpha u\|_{L^2(U)}
\leq C_W A\delta^{-2} h_\rho
\bigl(C_s A\delta^{-1} h_\rho\bigr)^m(m!)^s\|X\|_{H_\rho}.
\ee
The estimate for $m=0$ follows from the original $L^2$ bound.

\ese
\bse
\medskip\noindent\emph{Recovery in the base charts.} \enspace
In product coordinates write a unit vector as $\sum_i\omega_i e_i(x)$, with $\omega\in S^{n-1}$. Fiber integration against the fixed functions $\omega_i\omega_j$ recovers the orthonormal components of $X$ by inversion of their moment matrix on symmetric matrices. This matrix is positive definite because a quadratic form vanishing on the sphere vanishes identically. The fiber integrals are bounded on $L^2(S^{n-1})$ and commute with base derivatives. The finite covering estimates therefore bound the derivatives of these components by the same factorial bounds with rate
\be
B_\rho\coloneqq C_s h_\rho\max_{(U,W)} A/\delta.
\ee
The change to coordinate components uses products of the coefficients of the Gevrey coframe. Let $G\geq1$ be a common Gevrey growth rate for these products, so their derivatives of order $m$ have sup norm bounded by $C_{\rm fr} G^m(m!)^s$ on the compact coordinate subdomains. By Leibniz's formula, with $\beta\leq\alpha$ and $|\alpha|=m$, we obtain
\be
(|\beta|!)^s((m-|\beta|)!)^s\leq(m!)^s.
\ee
Summing the binomial coefficients with the rates of the two factors gives the rate $B_\rho+G$ for the coordinate components. There are at most $n^m$ multi-indices of length $m$. Summing the squared estimates in~\eqref{eq:projection-Gnorm} now proves the claimed bound, for example with
\bel{eq:gevrey-radius-general-metric}
r= \frac{1}{2 \sqrt n\,(B_\rho+G)}.
\ee
For a compact Gevrey subdomain, use boundary-adapted Gevrey charts extended to ambient neighborhoods and restrict the derivative integrals to the subdomain. The constants above may then depend on these extended charts.
\ese
\end{proof}

\begin{proposition}[From coordinate to spectral Gevrey norms]\label{prop:projection-derivative-to-spectral}
Keep the assumptions on the closed manifold, the metric and the coordinate cover in~\autoref{prop:projection-gevrey-metric}. In each chart write $L_{\mathrm B}= \sum_{|\beta|\leq2}a_\beta\del^\beta$ on the vector of tensor components. Choose common constants $A,H\geq1$ such that
\be
\|\del^\gamma a_\beta\|_\infty\leq A H^{|\gamma|}(|\gamma|!)^s
\ee
on the compact coordinate subdomains, using the matrix operator norm. Such constants exist since the coefficients are formed from the inverse metric, the connection and their derivatives. For any $r>0$ and any spectral radius satisfying
\bel{eq:gevrey-spectral-radius-from-derivatives}
 0<\rho<\frac{s}{e}\Big(2A\binom{n+2}{2}\Big)^{-1/(2s)}\min(r,(2H)^{-1})^{1/s},
\ee
there is a constant $C_\rho$ such that
\be
 \|X\|_{\Gcal_{s,\rho}(L_{\mathrm B})}\leq C_\rho\|X\|_{s,r;\widehat{\Mcal}}.
\ee
\end{proposition}

Together with~\autoref{prop:projection-gevrey-metric}, this proposition gives equality of the spectral and coordinate Gevrey classes on the closed reference manifold when the radius is allowed to vary. As $r$ tends to zero, the sufficient spectral radius has order $r^{1/s}$. The comparison uses derivative bounds on the full reference manifold. For data prescribed only on an observer subdomain, the ambient spectral norm requires an extension to that manifold.

\begin{proof}
\bse
We set $N_2=\binom{n+2}{2}$, $K=2AN_2$ and $B=\max(r^{-1},2H)$. The upper endpoint in~\eqref{eq:gevrey-spectral-radius-from-derivatives} is $\rho_*=(s/e)K^{-1/(2s)}B^{-1/s}$. We write $M=\|X\|_{s,r;\widehat{\Mcal}}$ and assume $M<\infty$. The finite-order Sobolev embeddings imply that $X$ is smooth. We first prove the estimate
\be
\|\del^\alpha L_{\mathrm B}^jX\|_{L^2}
\leq M K^j B^{m+2j}((m+2j)!)^s,\qquad m=|\alpha|,
\ee
on each compact coordinate subdomain, with the component norm used in~\eqref{eq:projection-Gnorm}. For $j=0$ it follows by bounding a summand of that norm. For the induction, let $q=m+2j+2$ and let $l=|\gamma|$ when $\gamma\leq\alpha$ derivatives act on a coefficient. Since $|\beta|\leq2$, the derivative on $L_{\mathrm B}^jX$ has total order, after counting the $2j$ iterates, at most $q-l$. The induction hypothesis and $B\geq1$ give
\be
\|\del^\alpha L_{\mathrm B}^{j+1}X\|_{L^2}
\leq AMK^j B^q
\sum_{|\beta|\leq2} \sum_{l=0}^m
\binom{m}{l}(H/B)^l (l!)^s((q-l)!)^s.
\ee
Here $\sum_{\gamma\leq\alpha,\,|\gamma|=l} \binom{\alpha}{\gamma}= \binom{m}{l}$. Since $\binom{m}{l} \leq\binom{q}{l}$ and $s\geq1$, the factorial factor multiplied by $\binom{m}{l}$ is bounded by $(q!)^s$. Summing the geometric series gives a factor at most $2$, and the sum over $\beta$ gives $N_2$. This proves the induction. Using a finite cover and equivalence of the component and metric norms gives a constant $C_g$ independent of $j$ such that
\be
\|L_{\mathrm B}^jX\|_{L^2(\gref)} \leq C_g M B_*^{2j}((2j)!)^s,\qquad B_*\coloneqq \sqrt K\,B.
\ee
\ese
\bse
All powers act on the original tensor before localization, so no derivatives of a partition of unity enter these bounds. For $t>0$, set $t_*=t/(e B_*^{1/s})$ and choose $2j= 2 \lfloor t_*/2 \rfloor$. The spectral projection onto $\lambda^{1/(2s)} \geq t$ satisfies
\be
\|\mathbf 1_{[t,\infty)}(L_{\mathrm B}^{1/(2s)})X\|_2
\leq C_g M t^{-2sj}B_*^{2j}((2j)!)^s
\leq C_g M e^{-2sj}
\leq C_g M e^{2s}e^{-\rho_* t}.
\ee
For $j\geq1$ we used $(2j)!\leq(2j)^{2j}$ and $2j\leq t_*$, while for $j=0$ the middle bound is the original $L^2$ estimate. Squaring the tail bound and integrating the identity $e^{2 \rho z}=1+ \int_0^z 2 \rho e^{2 \rho t} \,dt$ against the scalar spectral measure of $L_{\mathrm B}^{1/(2s)}$ associated with $X$ gives
\be
\|X\|_{\Gcal_{s,\rho}(L_{\mathrm B})}^2
\leq C_g^2 M^2 \Bigl(1+e^{4s} \frac{\rho}{\rho_*-\rho} \Bigr),
\qquad 0<\rho<\rho_*.
\ee
This proves the estimate for every $\rho$ in~\eqref{eq:gevrey-spectral-radius-from-derivatives}, with a uniform bound for $\rho\leq\rho_*/2$.
\ese
\end{proof}

\section{Geometry of the cosmological billiard}
\label{sec:billiard-geometry}

\subsection{Causal nature of the billiard chamber}
\label{subsec:proof-chamber-future}

\paragraph{Gram matrix.}
We prove Propositions~\ref{prop:chamber-future} and~\ref{prop:part-cone} on the causal geometry of the billiard chamber. We then relate the billiard walls to the exponential factors in the Einstein equations, bound the subdominant brackets and compare the components of a timelike vector. To prove~\autoref{prop:chamber-future}, we first check that the hyperplanes $w_A\cdot\va=0$ defining the chamber boundary are timelike, namely that $w_A$~are spacelike.
For completeness we compute all scalar products $G(w_A,w_B)$.
The wall one-forms have components $w_{1i} =1+ \delta_{i1}- \delta_{i(n-1)}- \delta_{in}$ and $w_{Ai} = \delta_{Ai}- \delta_{(A-1)i}$ for $2 \leq A\leq n$.  For $2 \leq A,B\leq n$, a direct calculation of $G(w_A,w_B) = \sum_{i,j} w_{Ai} G^{ij} w_{Bj}$ yields
\be
\aligned
G(w_1,w_1) & = 2, \\
G(w_1,w_A) & =- \delta_{A2} - \delta_{A(n-1)}, \\
G(w_A,w_B) & = 2 \delta_{AB} - \delta_{A(B-1)} - \delta_{(A-1)B} .
\endaligned
\ee
Therefore, $G(w_A,w_A) = 2>0$ for all $A\in\Acal$.
As an aside, the Gram matrix $(G(w_A,w_B))_{A,B\in\Acal}$ is known to be the Cartan matrix of a Ka\v{c}--Moody algebra (hyperbolic in dimensions $3 \leq n \leq 9$),
which plays a role in describing a dimensional reduction of the gravitational theory. Observe by direct calculation of components that
\be
- G(\barreV,\va) =(n-1) \vatot
= \smallsum_{A=1}^n (n-1+A\delta_{A<n}) w_A\cdot\va,
\ee
which is positive for $\va\in\Chamber(w)$, hence regardless of dimension the chamber is in the half-space which we used to define future-orientation.  The chamber can only contain spacelike or future causal vectors.

\paragraph{A future or partly future chamber.}

We determine the causal nature of chamber edges~$w^A$.
The edge~$w^n$ has vector components $w^{ni} = \frac{1}{n-1}(n-1) - \delta_{i<n} = \delta_{in}$, namely it is the $n$-th standard basis vector in~$\RR^n$, which is null and future-oriented.
For $1\leq A\leq n-1$, we have $\smallsum_i w^A{}_i =1-n-A$ and we calculate
\bel{explicit-GwupAwupA}
\aligned
G(w^A,w^A)
& = \smallsum_i (w^A{}_i)^2 - \frac{1}{n-1} \bigl(\smallsum_i w^A{}_i\bigr)^2 \\
& =4 (A-1) + (n-A+1) - \frac{1}{n-1} (A+n-1)^2 = \frac{1}{n-1} A(n-1-A) - 2 .
\endaligned
\ee
This quadratic polynomial is bounded above by its value at $A=(n-1)/2$, hence
\be
G(w^A,w^A) \leq (n-1)/4 - 2 =(n-9)/4 .
\ee
For $3\leq n\leq 9$ these edges are thus timelike, except for $n=9$ and $A=(n-1)/2=4$ for which the edge is null.
The edges are future-oriented since $\smallsum_i w^A{}_i =1-n-A<0$.
This establishes that all $n$~edges of the billiard chamber are future-oriented causal, hence every vector in the chamber $\Chamber(w)$ is a positive linear combination of these causal edges, including the timelike edge $w^1$, and is therefore future timelike. For $n\geq 10$ and $3\leq A\leq n-4$ we use the following lower bound on the quadratic polynomial
\be
G(w^A,w^A) \geq \frac{1}{n-1} 3(n-4) - 2 = \frac{n-10}{n-1} \geq 0,
\ee
with equality if and only if $n=10$ and $A=3$ or $n-4$.
As a result, in dimension $n=10$ the edges $w^3,w^6$ are null and the edges $w^4,w^5$ are spacelike, while in dimension $n\geq 11$ the edges $w^3,\dots,w^{n-4}$ are all spacelike.
For $n\geq10$ the remaining five edges $w^1,w^2,w^{n-3},w^{n-2},w^{n-1}$ are future-oriented timelike by~\eqref{explicit-GwupAwupA}.
To conclude, we exhibit vectors in the billiard chamber that are spacelike or timelike: for $n\geq 10$ the chamber features both spacelike and timelike edges~$w^A$, and for sufficiently small $\eps>0$, the vector $\va= w^A+ \eps\sum_B w^B$ belongs to the billiard chamber and has the same causal nature as~$w^A$.

\subsection{Restricted billiard chamber}
\label{subsec:proof-part-cone}

\paragraph{A reference vector in the chamber.}

Let us now prove~\autoref{prop:part-cone} stating that the restricted billiard chamber is non-empty.
The vector~$\barrew$ defined by $w_A\cdot\barrew=1$ is given explicitly by
\be
\barrew = \sum_A w^A, \qquad
\barrew_i = \sum_A w^A{}_i =i+1-2n .
\ee
Using $w^{1i} = \frac{1}{n-1}$ (cf.\ \autoref{lem:edge-basis}), the scalar product is
\be
G(\barrew,w^1)
= \smallsum_i w^{1i} \barrew_i
=- \tfrac{3}{2} n .
\ee
We have $\sum_i \barrew_i =-3n(n-1)/2$, hence the norm of~$\barrew$ is
\be
 G(\barrew,\barrew) = \smallsum_i (\barrew_i)^2 - \tfrac{1}{n-1} \bigl(\smallsum_i \barrew_i\bigr)^2 = \smallsum_i (i+1-2n)^2 - \tfrac{9}{4}n^2(n-1) =- \tfrac{1}{12} n(n-1)(26-n) .
\ee
As a consequence (which we shall not use), for dimensions $3\leq n\leq 25$ this vector is timelike; it is null for $n= 26$; and in higher dimensions it is spacelike.
Presently we only use the magnitude of this norm.

\paragraph{Future timelike vector in the restricted chamber.}

Consider the vector
\be
V = w^1 + \alpha \barrew
\ee
parametrized by $\alpha\in\RR$.
For $\alpha>0$ we have $w_A\cdot V= \delta_{1A}+ \alpha>0$ so $V$ is in the billiard chamber.  It satisfies the first condition defining the restricted billiard chamber provided $\alpha > 1/(n(n-1))$ since
\be
w_A\cdot V - \frac{1}{n^2} \sum_B w_B\cdot V
= \delta_{A1} + \alpha - \frac{1}{n^2} (1+n\alpha)
\geq \frac{n-1}{n} \Bigl( \alpha - \frac{1}{n(n-1)} \Bigr) .
\ee
On the other hand, by~\eqref{explicit-GwupAwupA} we have $G(w^1,w^1) =- \frac{n}{n-1}$ and this edge of the chamber is future timelike, as we have seen.
For sufficiently small $\alpha$, the vector $V$ remains timelike.
There remains to check that this smallness is compatible with $\alpha > 1/(n(n-1))$.  We take $\alpha= 2/(n(n-1))$ above the threshold and compute
\be
\aligned
G(V,V) & =- \frac{n}{n-1} - 3n\alpha - \tfrac{1}{12} n(n-1)(26-n) \alpha^2
\\
& =- \frac{3n^2 +17n + 26}{3n(n-1)} \qquad \text{at } \alpha= \frac{2}{n(n-1)},
\endaligned
\ee
so that $V$ is indeed timelike for this~$\alpha$, and, thus, in a neighborhood of that value.
Finally, we evaluate
\be
\aligned
(\smallsum_i V^i)^2 & =(n/(n-1) + 3n \alpha/2)^2
\\
& =(n+3)^2/(n-1)^2 \qquad \text{at } \alpha= \frac{2}{n(n-1)} .
\endaligned
\ee
At that value of $\alpha$ we have
\be
\frac{-G(V,V)}{(\smallsum_i V^i)^2} = \frac{(3n^2 +17n + 26)(n-1)}{3n(n+3)^2}
= \frac{n-1}{n+1} \frac{3n^3+20n^2 +43n+26}{3n^3+18n^2 +27n} > \frac{n-1}{n+1} \geq \frac{1}{2} .
\ee
This proves that $\Chamberred(w) \neq\emptyset$.

For $V\in\Chamberred(w)$, the inequality $n^2 w_B\cdot V > \sum_A w_A\cdot V$ defining the reduced chamber immediately implies $w_A\cdot V<(n^2-1)w_B\cdot V$ for $A\neq B$, using $\sum_C w_C\cdot V\geq w_A\cdot V+w_B\cdot V$.  There remains to consider $\smallsum_i V^i$.  We have
\be
\smallsum_i V^i = \smallsum_A \Bigl( 1 + \frac{1}{n-1} A \delta_{A<n} \Bigr) w_A\cdot V
\ee
by direct evaluation of both sides in components, using the concrete walls~\eqref{wA-concrete-walls}.  All coefficients are between $1$ and~$2$, not all equal, and all $w_A\cdot V$ are positive.  This gives the  comparison of $\smallsum_i V^i$ and $\smallsum_A w_A\cdot V$.  The lower bound by $w_B\cdot V$ is then immediate (and not optimal) while the upper bound by $2n^2w_B\cdot V$ arises from the definition of the restricted billiard chamber.
This concludes the proof of~\autoref{prop:part-cone}.

\subsection{Bounds on subdominant exponentials}

\paragraph{Products of distinct wall brackets.}
The separation of distinct walls controls the subdominant brackets without any modification of the potential.

\Needspace{4\baselineskip}
\begin{lemma}[Bounds on products of wall brackets]\label{lem:bound-product-bracket}
Under the rolling conditions, any product $W$ of $p\geq2$ distinct dominant wall brackets satisfies
\be
 W\leq e^{-2p\hsub}.
\ee
More generally, for a wall bracket of bracket order at least two and total degree $q$ in the dominant brackets, one has
\be
 W\leq (1+ \max_A e^{-2w_A\cdot\va})^{q-2}e^{-4\hsub}.
\ee
\end{lemma}
\begin{proof}
The ridge condition gives $e^{-2(w_A+w_B)\cdot\va} \leq e^{-4\hsub}$ whenever $A\neq B$. Multiplying the $p$ cyclic pair inequalities and taking the square root yields the first assertion. For the second one, select two distinct factors and bound every remaining factor by the maximum of the dominant brackets.
\end{proof}

\paragraph{Bounding all components by the total component.}
We now prove inequalities that are used for $\vb$ and $\va- \va(t_0)$, as well as other timelike vectors.

\begin{lemma}[Component bounds for a future timelike vector] \label{lem:fut-u}
Any future timelike vector~$u$ satisfies $u_{\textnormal{tot}} \coloneqq\sum_i u^i>0$ and
\bel{fut-u-1}
- \frac{n-2}{n} u_{\textnormal{tot}} < u^j < u_{\textnormal{tot}}, \qquad 1\leq j\leq n .
\ee
Any two future timelike vectors $u,v$ satisfy
\bel{fut-u-2}
0 < - G(u,v) \leq 2 \frac{n-1}{n} u_{\textnormal{tot}} v_{\textnormal{tot}} .
\ee
\end{lemma}

\begin{proof}
\bse
By symmetry it suffices to treat the case $j =1$.
Recall from~\eqref{barreV-def} that the vector~$\barreV$ with components $\barreV^i=1$ is timelike and future-oriented.
The vector~$z$ with components $z^i= \delta^i_1$ and the vector $2 \barreV-nz$ are both null and have negative scalar product with~$\barreV$ hence are future-oriented.  Their scalar products with the future timelike~$u$ are thus negative, and this gives $0<-G(z,u) =u_{\textnormal{tot}}-u^1$ and $0<-G(2 \barreV-nz,u) =(n-2)u_{\textnormal{tot}} + nu^1$, whence the inequalities~\eqref{fut-u-1}.
For \eqref{fut-u-2} note that
\be
-G(\barreV,\barreV) =n(n-1), \qquad G(- \barreV,u) =(n-1)u_{\textnormal{tot}}.
\ee
Decompose $u=(u_{\textnormal{tot}}/n) \barreV+u^\perp$ and $v=(v_{\textnormal{tot}}/n) \barreV+v^\perp$ with $u^\perp,v^\perp$ orthogonal to~$\barreV$.  The timelike nature of~$u$ implies $u_{\textnormal{tot}}^2(n-1)/n>|u^\perp|^2$ and likewise for~$v$ where $|\cdot|^2$ denotes the Euclidean norm induced by~$G$ on the hyperplane orthogonal to~$\barreV$.  Their scalar product is
\be
\aligned
-G(u,v) & = \frac{n-1}{n} u_{\textnormal{tot}} v_{\textnormal{tot}} - G(u^\perp,v^\perp)
\leq \frac{n-1}{n} u_{\textnormal{tot}} v_{\textnormal{tot}} + |u^\perp||v^\perp|
\endaligned
\ee
which is bounded as announced by twice the first term.
\ese
\end{proof}

\section{Nonlinear energy estimates}
\label{sec:nonlinear-energy}

\subsection{Nonlinear energy and momentum densities}

We derive a nonlinear energy estimate under the rolling conditions at order two, without commuting the evolution equations. In keeping with the choice of \STabLe\ variables, the energy involves first derivatives of the metric and has the same differential order as the linearized energy of~\autoref{part:2}. We write $\widehat\nabla$ for the time-independent Levi--Civita connection of the reference metric $g_{\ehat}$. All norms and contractions in this section, unless otherwise specified, use the evolving spatial metric $g$. Recall that $\hache=e^{- \vatot}$ is the ratio of the spatial and reference volume forms. We introduce the positive density and the associated flux
\bel{nonlinear-energy-density}
\aligned
 \Pcal^0& \coloneqq e^{-2 \vatot} \Big(|\vK|_g^2 + \tfrac14|\widehat\nabla g|_g^2 \Big),
 \qquad
 \Pcal^k \coloneqq e^{-2 \vatot} \vL\vK^{ij}g^{k\ell} \widehat\nabla_\ell g_{ij}.
\endaligned
\ee
We contract repeated coordinate indices. Here $\Pcal^k$ are the coordinate components of the flux. In~\autoref{part:2} we express the flux in the moving frame. The energy is integrated with respect to the fixed reference volume form. Unlike the Levi--Civita connection of $g$, the fixed reference connection records the spatial variations of the metric.

\Needspace{4\baselineskip}
\begin{proposition}[First-order energy in the STabLe variables]\label{prop:nonlinear-stable-density}

Let $A^j{}_{ki}$ denote the coefficients of $\widehat\nabla_{\ve_k} \ve_i= \sum_j A^j{}_{ki} \ve_j$. Then the density in~\eqref{nonlinear-energy-density} reads
\be
\aligned
 \Pcal^0 & = \sum_i(\vb^i)^2 + \frac12 \sum_{i<j} \wt{i}{j}(\vS_i{}^j)^2
 + \frac14\sum_{k,i,j} \wtot{k}{}
 \big(2 \delta_{ij} \ve_k(\va^i)+e^{\va^i- \va^j}A^j{}_{ki}
             +e^{\va^j- \va^i}A^i{}_{kj} \big)^2.
\endaligned
\ee
In addition, for any spatial unit covector $\nu$ in the metric $g$, one has
\be
 |\nu_k\Pcal^k|\leq \vL\Pcal^0 .
\ee
\end{proposition}

The two parts of the energy measure the weighted time and space derivatives of the metric. The exponential weights in the spatial contribution are of the same form as those entering the energy of \autoref{part:2}. Some of these weights need not be subdominant wall brackets; they are included in the energy and are not assumed to be small.

\begin{proof}
The first two terms follow from the formula for $\vK$ in~\eqref{gK-expr}. In the orthonormal frame $E_i=e^{\va^i} \ve_i$, the components of $e^{- \vatot} \widehat\nabla g$ are
\be
 -e^{\va^k- \vatot} \big(2 \delta_{ij} \ve_k(\va^i)+e^{\va^i- \va^j}A^j{}_{ki}+e^{\va^j- \va^i}A^i{}_{kj} \big).
\ee
Indeed this follows by differentiating $g(\ve_i,\ve_j)=e^{-2 \va^i} \delta_{ij}$ with the fixed connection. The flux bound follows from the Cauchy--Schwarz inequality.
\end{proof}

\subsection{Energy identity and constraint equations}

\paragraph{Energy identity.}
We show how the second derivatives of the metric combine with the derivatives of $\vK$ to give the divergence of the energy flux. The spatial Ricci curvature in a fixed connection has a wave part and a longitudinal part. Define the one-form
\be
 Z_j\coloneqq g_{jk}g^{ab}(\Gamma^k_{ab}- \widehat\Gamma^k_{ab}),
\ee
where $\Gamma$ and $\widehat\Gamma$ denote the connection coefficients of $g$ and $g_{\ehat}$. The connection difference formula gives
\be
 \Ric_{g,ij}=- \frac12 g^{ab} \widehat\nabla_a\widehat\nabla_b g_{ij}
 + \nabla_{(i}Z_{j)}+Q_{ij},
 \qquad |Q|_g\lesssim_n |\widehat\nabla g|_g^2 +|\widehat{\mathrm{Rm}}|_g,
\ee
where parentheses denote symmetrization and the curvature of the reference connection is viewed as a $(1,3)$ tensor. This follows by substituting $\Gamma^k_{ij}- \widehat\Gamma^k_{ij}= \tfrac12 g^{k\ell}(\widehat\nabla_i g_{j\ell}+ \widehat\nabla_j g_{i\ell}- \widehat\nabla_\ell g_{ij})$ in the curvature difference formula; commutation of the fixed derivatives produces the reference curvature term.

\begin{proposition}[Nonlinear first-order energy identity]\label{prop:nonlinear-stable-energy}
For any vacuum \STabLe\ flow in the billiard-time gauge, the density and flux in~\eqref{nonlinear-energy-density} satisfy
\bel{nonlinear-stable-balance}
 \del_t\Pcal^0+ \widehat\nabla_k\Pcal^k
 = 2e^{-2 \vatot} \vK^{ij} \big(\vL\nabla_i Z_j- \nabla_i\nabla_j\vL\big)+ \mathcal R_0,
\ee
where
\be
 |\mathcal R_0|\lesssim_n
 \big(\vL|\vK|_g+ \vL|\widehat\nabla g|_g+|\nabla\vL|_g\big)\Pcal^0
 +e^{-2 \vatot} \vL|\vK|_g|\widehat{\mathrm{Rm}}|_g.
\ee
\end{proposition}

\begin{proof}
\noindent{\bf 1.} \emph{Cancellation in the kinetic energy.} From the two ADM evolution equations~\eqref{Einstein-evol-ADM} and $\del_t\log\hache=- \vL\Tr_g\vK$, we first obtain
\bse
\be
\del_t(\hache^2|\vK|_g^2)= 2 \hache^2 \vK^{ij}(\vL\Ric_{g,ij}- \nabla_i\nabla_j\vL).
\ee
Indeed, the terms cubic in $\vK$ cancel against the time derivatives of the inverse metric and of the volume factor. The term involving the second derivatives of the metric in the Ricci contribution reads
\be
 -e^{-2 \vatot} \vL\vK^{ij}g^{ab} \widehat\nabla_a\widehat\nabla_b g_{ij}.
\ee
\ese

\vskip.2cm
\noindent{\bf 2.} \emph{Cancellation with the spatial energy.} For the first-order metric variable $\widehat\nabla g$, the metric evolution and the time-independence of the reference connection give the kinematic identity
\bse
\be
 \del_t(\widehat\nabla g)=-2 \vL\widehat\nabla\vK-2d\vL\otimes\vK.
\ee
Thus the time derivative of $\tfrac14\hache^2|\widehat\nabla g|_g^2$ contains the following term involving a derivative of $\vK$
\be
 - \hache^2 \vL g^{ab}g^{ii'}g^{jj'}(\widehat\nabla_b g_{i'j'})(\widehat\nabla_a\vK_{ij}).
\ee
\ese
Adding these two terms yields $- \widehat\nabla_k\Pcal^k$ up to derivatives of the contraction coefficients.

\vskip.2cm
\noindent{\bf 3.} \emph{Remaining terms.} Derivatives of $g^{-1}$ in space and time are controlled respectively by $|\widehat\nabla g|_g$ and $\vL|\vK|_g$ in the associated tensor norms. Likewise $d\log\hache= \tfrac12 \Tr_g(\widehat\nabla g)$. The derivatives of $\hache^2$, $g^{-1}$ and $\vL$ arising in the spatial energy and the divergence of the flux are therefore bounded by the first contribution to the estimate of $\mathcal R_0$. The Ricci remainder $Q$ is estimated by its displayed bound. The longitudinal terms and those involving the Hessian of the lapse are those displayed explicitly on the right of~\eqref{nonlinear-stable-balance}.
\end{proof}

\paragraph{The longitudinal terms.}

For these terms the momentum constraint gives an additional cancellation. Consider the one-form $J\coloneqq\vL Z-d\vL$. In the reference volume form used for the energy, the corresponding identity reads
\be
 2 \hache^2 \vK^{ij}(\vL\nabla_i Z_j- \nabla_i\nabla_j\vL) = 2 \widehat\nabla_i(\hache^2 \vK^{ij}J_j) -2 \hache^2 J^j\nabla_j\Tr_g\vK - \vK^{ij}J_j\nabla_i(\hache^2) -2 \hache^2 \vK^{ij}Z_j\nabla_i\vL .
\ee
Here we used $\operatorname{div}_g\vK=d\Tr_g\vK$ and, for any vector field $F$, the relation $\nabla_iF^i= \widehat\nabla_iF^i+F(\log\hache)$. The divergence term would produce an additional boundary flux of indefinite sign, which we do not discard. In the billiard-time gauge the trace evolution and volume identities read
\be
\del_t\Tr_g\vK=-\Delta_g\hache+ \hache|\vK|_g^2,\qquad
\del_t\hache=-\hache^2 \Tr_g\vK.
\ee
The lapse is determined algebraically, and its longitudinal contribution is given explicitly by
\be
\vL\nabla_i Z_j-\nabla_i\nabla_j\vL
= \hache\big(\nabla_i(Z_j-\nabla_j\log\hache)-\nabla_i\log\hache\nabla_j\log\hache\big).
\ee
We include this contribution in the energy estimate below; its control does not require a separate equation for the lapse.

\subsection{Energy estimates in pointed rolling developments}

We can integrate the energy identity on the shrinking observer domains without any incoming contribution from the associated flux. At the differential order considered here, we estimate the longitudinal term directly as a source, using the rolling bounds at order $2$.

\Needspace{4\baselineskip}
\begin{proposition}[Integrated nonlinear energy inequality]\label{prop:nonlinear-stable-integrated}
Let $\mathcal E(t)\coloneqq\int_{\Mcal_t} \Pcal^0\,d\vol_{\ehat}$. For any pointed rolling development, one has
\be
 \mathcal E'(t)\lesssim_n {} \sup_{\Mcal_t} \big(\vL|\vK|_g+ \vL|\widehat\nabla g|_g+|\nabla\vL|_g\big)\mathcal E(t) + \int_{\Mcal_t}e^{-2 \vatot}|\vK|_g \big(|\vL\nabla Z- \nabla d\vL|_g+ \vL|\widehat{\mathrm{Rm}}|_g\big) \,d\vol_{\ehat}.
\ee
\end{proposition}

\begin{proof}
Let $\nu$ be the outward $g$-unit conormal and let $v_\nu$ denote the physical outward normal velocity of the spatial boundary. Since the domains are decreasing and the lateral boundary is spacelike, $v_\nu<0$ and the tangent vector $\del_t+v_\nu\nu^\sharp$ to that boundary satisfies $- \vL^2 +v_\nu^2>0$. Hence $v_\nu<- \vL$. The Reynolds formula and the divergence theorem in the reference volume form give, using $d\vol_{\ehat}=e^{\vatot}d\vol_g$ and~\autoref{prop:nonlinear-stable-density}, the boundary contribution from the energy flux
\be
 \int_{\del\Mcal_t}e^{\vatot}(v_\nu\Pcal^0- \nu_k\Pcal^k) \,d\sigma_g
 \leq \int_{\del\Mcal_t}e^{\vatot}(v_\nu+ \vL)\Pcal^0\,d\sigma_g \leq 0.
\ee
The interior contributions are controlled by~\autoref{prop:nonlinear-stable-energy}.
\end{proof}

The coefficient of the energy involves the volume-rescaled second fundamental form $\vL\vK=\hache\vK$ and the first spatial derivatives of the metric and lapse. In particular, we have
\be
  |\nabla\vL|_g^2= \sum_i e^{2(\va^i- \vatot)} |\ve_i(\vatot)|^2 .
\ee
Introduce the two coefficients
\bse
\be
\aligned
 a(t)\coloneqq{} & \sup_{\Mcal_t}(\vL|\vK|_g+ \vL|\widehat\nabla g|_g+|\nabla\vL|_g),\\
 b(t)\coloneqq{} & \Bigl\|e^{- \vatot} \big(|\vL\nabla Z- \nabla d\vL|_g+ \vL|\widehat{\mathrm{Rm}}|_g\big)\Bigr\|_{L^2(\Mcal_t,\vol_{\ehat})}.
\endaligned
\ee
By Cauchy--Schwarz, the right-hand side in~\autoref{prop:nonlinear-stable-integrated} is bounded by $C_n(a(t)\mathcal E(t)+b(t)\mathcal E(t)^{1/2})$. Integrating the inequality for $\mathcal E^{1/2}$ (regularized at zero, if necessary) gives
\bel{eq:integrated-nonlinear-energy}
 \mathcal E(t)^{1/2} \leq \exp\Bigl(C_n\int_{t_0}^t a(s) \, ds\Bigr)
 \Bigl(\mathcal E(t_0)^{1/2}+C_n\int_{t_0}^t b(s) \, ds\Bigr).
\ee
\ese

To estimate $a$ and $b$ using the rolling bounds at order $\Klow=2$, we set
\be
 \kappa_{\mathrm{wall}}(t) \coloneqq\sup_{\Mcal_t} \max_{i,j,k,\ j\neq k} e^{\va^j+ \va^k- \va^i- \vatot},\qquad \kappa_{\mathrm{full}}(t) \coloneqq\sup_{\Mcal_t} \max_{i,j,k} e^{\va^j+ \va^k- \va^i- \vatot}.
\ee
The gravitational and causal propagation brackets control $\kappa_{\mathrm{wall}}$ but need not make the additional factors $e^{2\va^j-\va^i-\vatot}$ in $\kappa_{\mathrm{full}}$ small. These factors arise in the spatial gradient of the metric.

\Needspace{6\baselineskip}
\begin{proposition}[Weighted bounds for the nonlinear energy sources]\label{prop:nonlinear-energy-sources}
Under the rolling conditions at order $2$, the coefficients in the preceding energy inequality satisfy
\be
 a(t)\lesssim \sup_{\Mcal_t} e^{- \vatot}|\vK|_g+ \Phi_{1,0}(t)\kappa_{\mathrm{full}}(t), \qquad
 b(t)\lesssim \Phi_{2,0}(t)\kappa_{\mathrm{wall}}(t)\kappa_{\mathrm{full}}(t),
\ee
where the implied constants depend on the reference geometry and the volume of the initial spatial domain.
\end{proposition}

\begin{proof}
\noindent{\bf 1.} \emph{Connection and lapse estimates.} In the orthonormal frame $E_i=e^{\va^i} \ve_i$, the connection coefficients $\gamma^i{}_{jk}$ defined by $\nabla_{E_j}E_k= \sum_i\gamma^i{}_{jk}E_i$ satisfy
\bse
\be
 e^{- \vatot}|\gamma^i{}_{jk}|\lesssim \Phi_{1,0}(t)\kappa_{\mathrm{wall}}(t),
\ee
as follows from the commutator formula and the Koszul formula used in the proof of \autoref{prop:Kasner-symmetry-era}. For the reference connection we expand
\be
 \widehat\nabla_{\ve_k} \ve_i= \sum_p\Big(\ve_k(\ehat^{*p}(\ve_i))\ehat_p+ \ehat^{*p}(\ve_i)\widehat\nabla_{\ve_k} \ehat_p\Big).
\ee
The coefficients $A^j{}_{ki}$ and their first frame derivatives are thus bounded by constant multiples of $\Phi_{1,0}(t)$ and $\Phi_{2,0}(t)$, respectively, by the rolling bounds~\eqref{equa-allbounds} and the fixed reference geometry on $\overline{\Mcal_{t_0}}$. In view of \autoref{prop:nonlinear-stable-density}, we obtain
\be
 e^{- \vatot}|\widehat\nabla g|_g\lesssim \Phi_{1,0}(t)\kappa_{\mathrm{full}}(t).
\ee
\ese
\bse
Writing $\log\vL=-\vatot$, we estimate the first and second derivatives of $u\coloneqq\log\vL$ by
\be
\aligned
 e^{- \vatot}E_i(u)&=e^{\va^i- \vatot} \ve_i(u),\\
 e^{-2 \vatot}(\nabla du)(E_k,E_i)&=e^{\va^k+ \va^i-2 \vatot} \big(\ve_k\ve_i(u)+ \ve_k(\va^i)\ve_i(u)\big)
  - \sum_j e^{- \vatot} \gamma^j{}_{ki} \, e^{\va^j- \vatot} \ve_j(u).
\endaligned
\ee
Every causal propagation factor $e^{\va^i- \vatot}$ is bounded by $\kappa_{\mathrm{wall}}(t)$. Using $\nabla d\vL= \vL(\nabla du+du\otimes du)$ and the rolling bounds at order $2$, we obtain
\be
 |\nabla\vL|_g\lesssim \Phi_{1,0}(t)\kappa_{\mathrm{wall}}(t), \qquad
 e^{- \vatot}|\nabla d\vL|_g\lesssim \Phi_{2,0}(t)\kappa_{\mathrm{wall}}(t)^2.
\ee
\ese
These inequalities give the bound on $a(t)$.

\vskip.2cm
\noindent{\bf 2.} \emph{Longitudinal terms.} By the definition of the one-form $Z$, its coordinate components satisfy
\bse
\be
 Z_i=g^{jk} \big(\widehat\nabla_j g_{ki}- \frac12 \widehat\nabla_i g_{jk} \big).
\ee
Consequently, in the orthonormal frame, we obtain
\be
 Z(E_i)= \sum_j\Big((\widehat\nabla_{E_j}g)(E_j,E_i) - \frac12(\widehat\nabla_{E_i}g)(E_j,E_j)\Big).
\ee
Using the component formula for $e^{- \vatot} \widehat\nabla g$ in the proof of \autoref{prop:nonlinear-stable-density}, we find
\be
 |e^{- \vatot} Z(E_i)| + \max_k|\ve_k(e^{- \vatot}Z(E_i))|
 \lesssim \Phi_{2,0}(t)\kappa_{\mathrm{full}}(t).
\ee
\ese
\bse
Indeed, a derivative in the frame $\ve$ preserves each exponential weight and introduces only a derivative of its coefficient or of a metric exponent. Furthermore, the components of the covariant derivative of $Z$ read
\be
 e^{-2 \vatot}(\nabla_{E_k}Z)(E_i) ={} e^{\va^k- \vatot} \big(\ve_k+ \ve_k(\vatot)\big)(e^{- \vatot}Z(E_i)) - \sum_j(e^{- \vatot} \gamma^j{}_{ki})(e^{- \vatot}Z(E_j)).
\ee
Since $e^{\va^k- \vatot} \leq \kappa_{\mathrm{wall}}(t)$, the preceding estimates give
\be
 e^{-2 \vatot}|\nabla Z|_g\lesssim \Phi_{2,0}(t)\kappa_{\mathrm{wall}}(t)\kappa_{\mathrm{full}}(t).
\ee
\ese

\vskip.2cm
\noindent{\bf 3.} \emph{Reference curvature and source estimate.} The components of the curvature of the reference connection, viewed as a $(1,3)$ tensor, acquire exponential factors of the form
\bse
\be
 e^{\va^j+ \va^k+ \va^\ell- \va^i-2 \vatot}
 =e^{\va^j- \vatot}e^{\va^k+ \va^\ell- \va^i- \vatot},
 \qquad k\neq\ell,
\ee
after multiplication by $e^{-2 \vatot}$ and passage to the orthonormal frame. The components in the frame $\ve$ are uniformly bounded on the initial spatial domain by the reference curvature bound and the change-of-frame bounds. Hence we find
\be
 e^{-2 \vatot}|\widehat{\mathrm{Rm}}|_g\lesssim \kappa_{\mathrm{wall}}(t)^2.
\ee
Combining the estimates on $\nabla Z$, $\nabla d\vL$ and the reference curvature, and using $\vL=e^{-\vatot}$, we arrive at
\be
 e^{- \vatot} \big(|\vL\nabla Z- \nabla d\vL|_g+ \vL|\widehat{\mathrm{Rm}}|_g\big)\lesssim \Phi_{2,0}(t)\kappa_{\mathrm{wall}}(t)\kappa_{\mathrm{full}}(t).
\ee
\ese
The bound on $b(t)$ follows since $\vol_{\ehat}(\Mcal_t)\leq \vol_{\ehat}(\Mcal_{t_0})$.
\end{proof}

Under the assumptions of~\autoref{prop:basic-bounds-timelike}, in particular $\sup_t\Phi_{2,\mathrm{rel}}(t)<1$ in~\eqref{eq:relative-wall-factor}, the squeezing estimates give
\be
 e^{- \vatot}|\vK|_g\lesssim_n |\vb|, \qquad
 \kappa_{\mathrm{wall}}(t)\lesssim_n e^{\hstop(t)} \sup_{\Mcal_t}|\vb|.
\ee
Indeed, the sum of the adjacent shear contributions to $e^{-2 \vatot}|\vK|_g^2$ is bounded by $2\Ucal_{\dom}$. At each $(t,x)$ the subdominant symmetry brackets satisfy
\be
 \sum_{i+1<j} \wt{i}{j}(\vS_i{}^j)^2
  \lesssim_n \Xi_{\vS}^2\big(\max_A W_A(t,x)\big)\big(1+\max_A W_A(t,x)\big)^2 e^{-2\hsub}
 \lesssim_n\Phi_{2,\mathrm{rel}}\Ucal_{\dom},
\ee
by the pointwise comparison~\eqref{eq:wall-potential-comparison} and the persistent wall bound~\eqref{eq:rolling-wall-bound}. Since $\Ucal_{\dom}\leq-G(\vb,\vb)\lesssim_n|\vb|^2$, the estimate for the volume-rescaled second fundamental form follows. By~\autoref{lem:subdom-brack}, the squares of the weights entering $\kappa_{\mathrm{wall}}$ are bounded at $(t,x)$ by
\be
 \big(\max_A W_A(t,x)\big)\Big(1+\big(1+\max_A W_A(t,x)\big)^2 e^{-2\hsub}\Big)
 \lesssim_n e^{2\hstop}\Ucal_{\dom}(t,x),
\ee
since $\Phi_{2,\mathrm{rel}}<1$ and $\Phi_{2,0}\geq1$. We take the spatial supremum only after this comparison.

In particular, the coefficients in the energy inequality are bounded by
\be
 a(t)\lesssim \sup_{\Mcal_t}|\vb| + \Phi_{1,0}(t)\kappa_{\mathrm{full}}(t), \qquad
 b(t)\lesssim \Phi_{2,0}(t)e^{\hstop(t)} \kappa_{\mathrm{full}}(t)\sup_{\Mcal_t}|\vb|.
\ee
Substituting these bounds in~\eqref{eq:integrated-nonlinear-energy} controls the nonlinear energy on compact time intervals. A uniform bound as $t\to+\infty$ would require further control of the weights in $\kappa_{\mathrm{full}}$. We derive the linearized estimate in~\autoref{sec:linearized-energy} and its higher-order version in~\autoref{sec:energy}.

\section{Estimates for the stopped developments in spatial dimension three}
\label{app:stopped}

\leavevmode We give the estimates used in~\autoref{sec:three-probabilistic-bootstrap}. The concentration estimate~\eqref{eq:lamantin-one-test} for positive volume is an additional hypothesis. The Hausdorff dimension estimate in~\autoref{thm:lamantin-infinite-dimension} uses only the two stopping conditions~\eqref{eq:lamantin-stops} and is independent of this hypothesis.

\subsection{The square of the corrected product at the last entrance}
\label{subsec:stopped-product}

\paragraph{The coefficient that has just changed.}
We use the projected law of~\autoref{prop:lamantin-uniform-slope} with the accuracy of~\autoref{lem:lamantin-slope-secant}, $1<s_{\rm seed}<s<2$ and $\beta>2$. Take the stopped developments of~\autoref{subsec:lamantin-longitudinal} on the doubled balls~\eqref{eq:elephant-radius} in billiard time. Compare two first small exits~\eqref{eq:lamantin-small-exit} as in~\autoref{lem:lamantin-common-word}, fixing the center, noises, $\eta$, angle $\varphi_D$, radial interval and final chamber. Write $v=r_m$, $2^j\leq 2+v<2^{j+1}$, $j\geq J=\lfloor\sqrt{B_L}\rfloor$, $g=A_m$, $b=3-g$. Thus $C_1=T/2$, $C_2=S/2$, $C_b(v)=Z_m^+$ and $C^+(v)=C_g(v)$. We evaluate all traces at the center after differentiating at fixed times.

For each history take $a_0=\mathfrak a(t_0)$ and $m_0=m(y^3)$ in~\eqref{eq:elephant-seed}. Put
\bel{eq:lamantin-individual-scales}
 r_1^*=\sqrt{Lm_0},\qquad r_2^*=1/r_1^*,\qquad
 Y_A(t)=\frac{2r_A^* C_A(t)}{\sqrt{a_0}}\quad(A=1,2).
\ee
At each reflection $i$ with $A_i=g$ set
\bel{eq:lamantin-signed-ratio}
 R_i=\frac{Y_b(l_i)+Y_b(r_i)}{2Y_g(l_i)},\qquad
 D_i^*=\frac{(ST)(r_i)-(ST)(l_i)}{2}.
\ee

\begin{proposition}[A signed comparison for an individual outgoing coefficient]\label{prop:lamantin-signed-individual}
Under the preceding hypotheses, suppose the transfers~\eqref{eq:three-transfer-table} hold with rapidly decreasing errors on completed reflections and the corresponding free estimates hold between them. Assume polynomial bounds at the traces and the active lower margin at entry. For each of the two histories define
\bel{eq:lamantin-signed-individual}
 \begin{aligned}
 \mathcal S_b={}&Y_b(w)^2-Y_b(t_0)^2+
       \frac4{a_0}\sum_{\substack{k\leq i\leq m\\ A_i=g}} R_iD_i^*\\
 &+\mathbf1_{\{b=2\}}\frac{r_2^*}{\sqrt{a_0}}
       \sum_{\substack{k\leq i\leq m\\A_i=3}}
       \bigl(Y_2(l_i)+Y_2(r_i)\bigr)
       \frac{u_i W_i}{C_3(l_i)},\qquad W_i=\vS_1{}^3(l_i,x_*).
 \end{aligned}
\ee
Use $w$ and $k$ of~\eqref{eq:lamantin-common-index}. For each fixed $N_0>0$,
\bse
\bel{eq:lamantin-individual-band}
 Y_b(v)^2=Y_b(t_0)^2+\mathcal S_b+O_{N_0}((1+j)^{-N_0}),
 \qquad 0\leq Y_b(v)^2\leq C(1+j)^{-2}.
\ee
For any two such exits with $\nu_2>\nu_1$, writing $\Delta$ for the second value minus the first, one has
\bel{eq:lamantin-individual-spread}
 \Delta\mathcal S_b\geq c(\nu_2-\nu_1)-C(1+j)^{-2}.
\ee
\ese
\end{proposition}

\begin{proof}
By~\eqref{eq:lamantin-variable-slope}, \eqref{eq:elephant-momentum} and~\eqref{eq:lamantin-slope-normalization},
\begin{equation*}
 (Y_1(t_0)^2,Y_2(t_0)^2)
 =\frac{\bigl(1,4\kappa^2(p_1(\sigma)-p_2(\sigma))^2\bigr)}
        {\nu G(p'(\sigma),N)}+O(L^{-1}).
\end{equation*}
Indeed $T(t_0)$ equals one up to the projection error and $S(t_0)=2\kappa Lm_0(p_1-p_2)+O(L^{-1})$. The factors $Lm_0$ cancel. The explicit errors have parameter derivatives $O(1/L)$. For different boxes use the projection error estimate and $|\Delta\sigma|\lesssim e^{-cL^{1/3}}|\Delta\nu|$ of~\autoref{lem:lamantin-slope-secant}. Thus the remainders differ by $O(|\Delta\nu|/L)$, and positivity on the compact arc gives $\Delta(Y_b(t_0)^2)\leq-c\Delta\nu$.

At wall $g$, $Y_g$ is protected and $Y_1Y_2=ST/a_0$. Up to rapidly decreasing errors,
\begin{equation*}
 \Delta_i(Y_b^2)=
 \frac{Y_b(l_i)+Y_b(r_i)}{Y_g(l_i)}
                   \Delta_i(Y_1Y_2)=\frac4{a_0}R_iD_i^* .
\end{equation*}
At wall $b$ the factor $Y_b$ is protected. At wall $3$ only $S$ changes, by $u_iW_i/C_3(l_i)$ to leading order. Multiplication by the sum of the traces gives the last sum in~\eqref{eq:lamantin-signed-individual}. The logarithmic count and polynomial costs, including division by the active coefficient at entry, leave total errors $O_M(d_w^{-M})$ for each $M$, since only passages and flights after $w$ are used. Now $d_w\asymp2^{j/5}$. Apply~\eqref{eq:lamantin-small-exit} with bounded normalizations, then subtract the identities to obtain~\eqref{eq:lamantin-individual-spread}.
\end{proof}

\paragraph{A common positive term in the square of the corrected product.}
For the remaining identities we need only one history, with the geometric and velocity comparisons~\eqref{eq:lamantin-common-crossings}--\eqref{eq:lamantin-common-speeds} at a completed exit. On the ray from $P$ put
\bse
\bel{eq:lamantin-reverse-speeds}
 \check u_i=w_{A_i}\cdot U^{(i-1)}(P-\omega_D)
           =-e^{2s_i}\widehat u_i,\qquad
 \Pi_m=-\sum_{\substack{h<i\leq m\\A_h+A_i=3}}\check u_h\widehat u_i .
\ee
Indeed the mirror annihilates the ray at $s_i$. The crossing is from the positive side of the incoming chamber, so $\widehat u_i<0$ and $\check u_i>0$. We set
\bel{eq:lamantin-square-remainder}
 \mathcal R(v)=\mathfrak w(v)^2-\mathfrak w(t_0)^2-\Pi_m/B_L^2 .
\ee
\ese

\begin{lemma}[The two orders of reflection in the square of the product]\label{lem:lamantin-square-changes}
Assume the transfer hypotheses of Proposition~\ref{prop:lamantin-signed-individual} through one spatial derivative, the differentiated free velocity reflection estimates through order two as in~\eqref{eq:second-free-defects}, and the free constraint through order two with rapidly decreasing errors. Use the fixed frame and polynomial bounds of Lemma~\ref{lem:lamantin-transport-scale}, with the same initial accuracy through order two. Assume the logarithmic count, the free speed estimates and the duration bounds used in Lemma~\ref{lem:lamantin-continuous}.

At free times put $E=\ve_3$, $q=Q/2=ST/2-B$, $B=E(2\vbtot+\vb^1)$, $H=C_1 C_2$ and $J_g=C_{3-g}EC_g$ for $g=1,2$. Define
\bel{eq:lamantin-later-signed}
 p_{g,h}=\sum_{\substack{h<i\leq m\\A_i=g}}u_i .
\ee
At entry to wall $g=A_h=1,2$ write $p=p_{g,h}$, $r=p_{3-g,h}$, $u=u_h$, $\chi=\chi_h$ of~\eqref{eq:three-source-terms}, $d=\chi-E\log|C_g|$. Freeze the components of $E$ in the reference frame at the center to obtain $X$. Set $\sigma_1=1$, $\sigma_2=-1$ and
\bse
\bel{eq:lamantin-square-local}
 \begin{aligned}
 F_h={}&-\mathbf1_{\{g=2\}}u(\vb^1+\vb^2)\chi^2
       -2\sigma_g u\vb^1(v)\chi^2
       +2ru E\chi-2r(E^2-X^2)u\\
 &+2\chi\bigl(uB+(2r-p)Eu\bigr)
       +2(p-r)(Eu-u\chi)d-4uHd .
 \end{aligned}
\ee
At wall $3$ define instead
\bel{eq:lamantin-square-third}
 F_h=-2u_h\chi_h q(l_h)+u_h^2\chi_h^2
            -4\sum_{g=1,2}p_{g,h}\Delta_h J_g .
\ee
\ese
Then one has, uniformly in the last exit,
\bel{eq:lamantin-square-identity}
 \mathfrak a(v)^2\mathcal R(v)=
       -4\sum_{g=1,2}p_{g,0}J_g(t_0)+\sum_{h=1}^m F_h+o_L(1).
\ee
The first term in~\eqref{eq:lamantin-square-local} is nonnegative up to rapidly decreasing errors. In particular no derivative of a logarithm at the possibly vanishing outgoing value is required.
\end{lemma}

\begin{proof}
The logarithmic count and free speed estimates on doubled radial intervals give $|p_{g,h}|\lesssim D_h^{-1}(1+\log D_h)^a$ for a fixed $a$. We omit rapidly decreasing errors, summable even after polynomial losses at their own scales. At walls $1,2$ we have $\Delta_h q=-u\chi$, so
\bse
\bel{eq:lamantin-expand-square}
 \Delta_h(q^2)=-4uJ_g-4uHd+2uB\chi+u^2\chi^2 .
\ee
At these walls $E$ and $C_g$ are protected, and $2\Delta_h C_{3-g}=(Eu-u\chi)/C_g$. Writing $G_*=E\log|C_g|$, we therefore obtain
\bel{eq:lamantin-differentiate-j}
 2\Delta_h J_g=(Eu-u\chi)G_*,\qquad
 2\Delta_h J_{3-g}=E(Eu-u\chi)-(Eu-u\chi)G_* .
\ee
\ese
At wall $3$ retain $\Delta_h q=-u_h\chi_h$ and the actual changes of both $J_g$. Expand each incoming $J_g$ from $t_0$ in the sum of $-4u_iJ_g(l_i)$. This gives
\begin{equation*}
 -4\sum_{g=1,2}p_{g,0}J_g(t_0)
     -4\sum_{h=1}^m\sum_{g=1,2}p_{g,h}\Delta_h J_g .
\end{equation*}
Free errors carry only subsequent speeds. At wall $g=1,2$, substituting~\eqref{eq:lamantin-differentiate-j} and adding the remaining terms of~\eqref{eq:lamantin-expand-square} yields
\bse
\bel{eq:lamantin-after-parts}
 \begin{aligned}
 -2rE^2u+2ruE\chi
  &+\bigl(u^2+2u(p-r)\bigr)\chi^2+2\chi\bigl(uB+(2r-p)Eu\bigr)\\
  &+2(p-r)(Eu-u\chi)d-4uHd .
 \end{aligned}
\ee
The changes of $\vb^1$ are $-u_i,u_i,0$ at walls $1,2,3$, so $p-r=\sigma_g(\vb^1(r_h)-\vb^1(v))$ to leading order. At walls $1,2$ respectively $\vb^1(r_h)$ equals $-u/2,\vb^2(l_h)$ to this accuracy. Hence
\bel{eq:lamantin-square-sign}
 u^2+2u(p-r)
 =-\mathbf1_{\{g=2\}}u(\vb^1+\vb^2)(l_h)-2\sigma_g u\vb^1(v)
       +O_M(D_h^{-M})
\ee
\ese
The first term is nonnegative up to rapidly decreasing errors by the free constraint and $\vb^1+\vb^2\geq0$ on the future causal cone.

Let $k_\pm=P\pm\omega_D$, $Z=(U^{(h-1)})^{-1}X^2\vb(l_h)$ and $a_h=\mathfrak a(l_h)$. Transport as in~\eqref{eq:lamantin-fixed-transport} gives $|Z|\lesssim L^{-1}$ by the initial second derivative bound since $X$ is frozen and unfolding costs only powers on errors. The twice differentiated constraint and Step~{\bf 3} of~\autoref{lem:lamantin-transport-scale} give
\bse
\bel{eq:lamantin-second-projection}
 \begin{aligned}
 G(\lambda k_+,Z)+G(X\vb,X\vb)(l_h)&=O_M(D_h^{-M}),\\
 G(X\vb,X\vb)(l_h)&=a_h^2/B_L^2+O_M(D_h^{-M}).
 \end{aligned}
\ee
Since $G(k_+,k_-)=-2$, the $k_-$ component is $a_h^2/(2\lambda B_L^2)$ to this accuracy. The mirror form annihilates $\Gamma(s_h)$ and has squared norm two. Its evaluations on $N,k_+,k_-$ are bounded by $\sqrt2,\sqrt2 e^{-s_h},\sqrt2 e^{s_h}$, respectively, since $k_\pm=e^{\mp s_h}(\Gamma\pm\dot\Gamma)(s_h)$. Thus
\bel{eq:lamantin-second-reverse}
 X^2u_h=\frac{a_h^2}{2\lambda B_L^2}\check u_h+O(L^{-1}).
\ee
\ese
In $-2r X^2u_h$ replace $r$ by $\lambda\sum_{i>h,\, A_i=3-g}\widehat u_i$ using~\eqref{eq:lamantin-common-speeds}. The errors sum to $o_L(1)$ by the preceding speed bound and $\lambda\asymp L^{-1}$. In particular $|\check u_h|\sum_{i>h}|\widehat u_i|\lesssim(1+\log D_h)^a$. Thus~\eqref{eq:lamantin-scale-bounds} allows us to replace $a_h^2$ by $\mathfrak a(v)^2$ with summable cost $o_L(1)$ and $q(t_0)^2$ by $\mathfrak a(v)^2\mathfrak w(t_0)^2+o_L(1)$. We obtain $\mathfrak a(v)^2\Pi_m/B_L^2$, leaving the frame difference in~\eqref{eq:lamantin-square-local}.
\end{proof}

\paragraph{A necessary loss for the smaller corrections.}
We use $W_{j-j_{\rm in}}$ for the square root in~\eqref{eq:lamantin-relaxed} at the time scale $2^j$. This quantity is distinct from the shear component $W_i$ in~\eqref{eq:lamantin-signed-individual}.

\begin{corollary}[Size of the negative remainder at a complementary exit]\label{cor:lamantin-square-alternative}
Under the hypotheses of Lemma~\ref{lem:lamantin-common-word}, assume the mass comparison~\eqref{eq:lamantin-count-compare}, the velocity and alternation estimates used for~\eqref{eq:lamantin-ordered-lower}, and the initial and exit bounds~\eqref{eq:lamantin-slope-normalization} and~\eqref{eq:lamantin-exit-interval} with the actual change~\eqref{eq:lamantin-normal-change}. Retain the histories satisfying~\eqref{eq:26-mass-envelope} with $s=\log B_L$. At any first small exit $v$ of index $j\geq J$ in the strict complement of~\eqref{eq:26-large}, put $W=W_{j-j_{\rm in}}$. For some uniform $c>0$ one has
\bel{eq:lamantin-negative-alternative}
 |C^+(v)|\geq c(1+j)W/B_L
 \qquad\text{or}\qquad
 \mathcal R(v)\leq-c W^2/B_L^2 .
\ee
Under the additional assumptions of Lemma~\ref{lem:lamantin-square-changes} the second case requires a negative contribution of order at least $W^2/B_L^2$ from the terms of~\eqref{eq:lamantin-square-identity} other than the nonnegative square.
\end{corollary}

\begin{proof}
We first show that $W^2\lesssim B_L^2+1+j+\Pi_m$. Here we use the masses of~\eqref{eq:lamantin-masses} starting at the first reflection, so the entire history is included. In each preceding dyadic interval of large mass $M_D$ the walls alternate. Intervals meeting wall $3$ have bounded mass. Split the ordered list into two portions with masses $M_D/2+O(1)$ using the boundedness of each normalized speed. In either portion the two wall masses differ by $O(1)$, by the alternating speed estimate in the proof of~\eqref{eq:lamantin-ordered-lower}. Thus both walls contribute at least $M_D/8$ to each portion for large $M_D$. For each pair in the indicated order,~\eqref{eq:lamantin-common-speeds} and the polynomial lower bound on the normal speed give
\begin{equation*}
 -\check u_h\widehat u_i
   =e^{2s_h}|\widehat u_h\widehat u_i|
   \asymp \widetilde t_h |u_h u_i|
   \asymp \sqrt{\widetilde t_h\widetilde t_i}\,|u_hu_i| .
\end{equation*}
All other pairs contribute nonnegatively. Bounded masses and incomplete boundary passages cost $O(1+j)$ by~\eqref{eq:lamantin-count-compare}.

With $\ell_j=1+\log(1+j)$ we have $W\geq B_L$ and $W\gtrsim j/\ell_j$ by~\eqref{eq:26-mass-envelope}, since $j_{\rm in}=o(J)$. Hence $1+j=o_L(1)W^2$ uniformly, and~\eqref{eq:lamantin-slope-normalization} gives $\mathfrak w(t_0)^2+\Pi_m/B_L^2\geq c_1W^2/B_L^2$. If the first bound of~\eqref{eq:lamantin-negative-alternative} fails, the exit interval and the strict complement of~\eqref{eq:26-large} imply $|\mathfrak w(v)|\leq(\ell_j^{-\gamma}+Cc)W/B_L$, where $\gamma$ is the exponent denoted by $b$ in that test. Choose $c$ small and then $L$ large and subtract. The initial sum in~\eqref{eq:lamantin-square-identity} is $o_L(1)$ by the initial bounds and the speed sum. Now use~\eqref{eq:lamantin-square-sign}.
\end{proof}

\paragraph{A negative contribution before the last reflection.}
To isolate the last reflection we absorb the terms containing $d$ into corrected products. Use $q,H,E,B$ as in~\autoref{lem:lamantin-square-changes} and denote the torsion difference in~\eqref{eq:three-source-terms} by $A$, so that
\begin{equation*}
 A=\vT^1{}_{13}-\vT^2{}_{23},\qquad \tau=\vT_3,\qquad
 V=\vT^2{}_{13},\qquad z=\vb^2-\vb^1 .
\end{equation*}
Define two products at the free traces by
\bel{eq:lamantin-corrected-j}
 K_1=J_1-H(A+\tau),\qquad
 K_2=J_2+HA+zC_1V .
\ee
These expressions involve no division. In particular they are defined on both sides of a change of sign.

\begin{lemma}[The last term in the square of the corrected product]\label{lem:lamantin-final-square}
Under Lemma~\ref{lem:lamantin-square-changes}, use the component transfers in Step~{\bf 1} of Proposition~\ref{prop:three-scalar} at walls $1,2$ with rapidly decreasing errors. In~\eqref{eq:lamantin-square-identity} one may replace $J_g$ by $K_g$ at $t_0$ and in~\eqref{eq:lamantin-square-third}, provided one replaces the two terms containing $d$ in~\eqref{eq:lamantin-square-local} by
\bel{eq:lamantin-corrected-terms}
 2r(Eu-u\chi)\tau-4rV\Delta_h(zC_1).
\ee
Write $\widetilde F_h$ for the resulting summands, with $p,r$ still calculated through the true last exit $v=r_m$. If $A_m=1$ or $2$, for every fixed $N_0$ one has
\bel{eq:lamantin-final-square}
 \widetilde F_m=(u_m\chi_m+B(l_m))^2-B(l_m)^2
                    +O_{N_0}(D_m^{-N_0}).
\ee
\end{lemma}

\begin{proof}
At entry to wall $g=1,2$ we have $K_g=H\chi$. To leading order $E,V,\tau$ are protected, as are $C_1,A$ at wall $1$. At wall $2$, $C_2$ is fixed, $z$ changes from $u$ to $-u$ and $A$ increases by $2uV/C_2$, preserving $A+zV/C_2$. Hence $\Delta_h K_g=\chi\Delta_hH$. Using $K_1+K_2=EH-H\tau+zC_1V$ and $2\Delta_hH=Eu-u\chi$ gives
\begin{equation*}
 \begin{aligned}
 \Delta_h K_g&=\chi\Delta_hH,\\
 \Delta_h K_{3-g}&=E\Delta_hH-(\chi+\tau)\Delta_hH+V\Delta_h(zC_1),\\
 \Delta_h(q^2)&=-4uK_g+2uB\chi+u^2\chi^2 .
 \end{aligned}
\end{equation*}
In the expansion from $t_0$ multiply the two differences by $-4p,-4r$, respectively. Substitution gives~\eqref{eq:lamantin-after-parts} with~\eqref{eq:lamantin-corrected-terms}. At wall $3$ take the full changes of~\eqref{eq:lamantin-corrected-j}. The extraction of $\Pi_m$ and the error estimates are unchanged. At $m$ both later sums vanish, giving~\eqref{eq:lamantin-final-square}.
\end{proof}

\paragraph{Choice of the last weight.}
\label{subsec:lamantin-terminal-weight}
To control the terminal term~\eqref{eq:26-terminal-term} we expand the square only up to the last entrance and weight the last speed separately. Use the notation of~\autoref{lem:lamantin-final-square} with $v=r_m$, $g=A_m\in\{1,2\}$. Here $\theta$ denotes a weight chosen after spatial differentiation. Put
\bel{eq:lamantin-terminal-data}
 \begin{aligned}
 P_-&\coloneqq(ST)(l_m)/2,& P_+&\coloneqq(ST)(v)/2,&
 B_-&\coloneqq B(l_m),& B_+&\coloneqq B(v),\\
 s_h^*&\coloneqq(\vb^1+\vb^2)(l_h),&
 \theta_*&\coloneqq\min\{1,(s_m^*)_+/|u_m|\},&
 0&\leq\theta\leq\theta_*,& \alpha&\coloneqq(1+\theta)/2 .
 \end{aligned}
\ee
The sign convention is $u_i<0$. Put $\alpha_m=\alpha$, $\alpha_i=1$ for $i<m$. For $h<m$ we use the weighted sums
\bel{eq:lamantin-terminal-weights}
 p_{a,h}(\alpha)\coloneqq\sum_{\substack{h<i\leq m\\A_i=a}}\alpha_i u_i,
 \qquad
 \Pi_m(\alpha)\coloneqq-\sum_{\substack{h<i\leq m\\A_h+A_i=3}}
                       \alpha_i\check u_h\widehat u_i .
\ee
The components in~\eqref{eq:lamantin-reverse-speeds} give $\Pi_m/2\leq\Pi_m(\alpha)\leq\Pi_m$. For $h<m$ at wall $a=A_h=1,2$ use $p=p_{a,h}(\alpha)$, $r=p_{3-a,h}(\alpha)$ and the entry quantities in~\eqref{eq:lamantin-square-local} and~\eqref{eq:lamantin-corrected-j}. Define
\bse
\bel{eq:lamantin-terminal-remainder}
 \begin{aligned}
 L_h(\alpha)\coloneqq{}&
  2r\bigl(uE\chi-(E^2-X^2)u\bigr)
  +2\chi\bigl(uB+(2r-p)Eu\bigr)\\
 &+2r(Eu-u\chi)\tau-4rV\Delta_h(zC_1).
 \end{aligned}
\ee
At wall $3$ we keep both changes of the corrected products, and put
\bel{eq:lamantin-terminal-third}
 L_h(\alpha)\coloneqq
 -2u_h\chi_h q(l_h)+u_h^2\chi_h^2
       -4\sum_{a=1,2}p_{a,h}(\alpha)\Delta_h K_a .
\ee
\ese

\begin{proposition}[A positive quadratic contribution before the last entrance]\label{prop:lamantin-terminal-weight}
In dimension $3$, consider a stopped vacuum development in the billiard-time gauge and a completed reflection $m$ at wall $1$ or $2$. Assume the transfer, derivative, constraint and geometric comparison hypotheses of Lemma~\ref{lem:lamantin-final-square}, with the polynomial bounds there. With the choices~\eqref{eq:lamantin-terminal-data}--\eqref{eq:lamantin-terminal-third}, put
\begin{equation*}
 z_* \coloneqq
 \begin{cases}
  \theta |u_m|/2,&g=1,\\
  (s_m^*-\theta |u_m|)/2,&g=2 .
 \end{cases}
\end{equation*}
Then one has
\bel{eq:lamantin-terminal-identity}
 \begin{aligned}
 (P_--B_-)^2-4\alpha u_m K_g(l_m)
 &=q(t_0)^2+\frac{\mathfrak a(v)^2}{B_L^2}\Pi_m(\alpha)
       +\sum_{h<m} L_h(\alpha)\\
 &\quad+\sum_{\substack{h<m\\A_h=1}}2|u_h|z_*\chi_h^2
       +\sum_{\substack{h<m\\A_h=2}}|u_h|(s_h^*-2z_*)\chi_h^2
       +o_L(1).
 \end{aligned}
\ee
Both sums of squares in the second line are nonnegative up to a total error $o_L(1)$, uniformly in $m$ and the weight. The left side equals
\bel{eq:lamantin-terminal-traces}
 B_-^2-\theta P_-^2+
 P_-\bigl((1+\theta)(P_+-B_+)+(\theta-1)B_-\bigr)
   +O_N(D_m^{-N})
\ee
for every fixed $N>0$. No derivative of the coefficient changed by reflection $m$ is taken at its exit.
\end{proposition}

\begin{proof}
Expand $q(l_m)^2$ by~\autoref{lem:lamantin-final-square} and add $-4\alpha u_m K_g(l_m)$. Expanding all incoming $K_a$ from $t_0$ gives for the terms involving these products
\begin{equation*}
 -4\sum_{a=1,2}p_{a,0}(\alpha) K_a(t_0)
    -4\sum_{h<m}\sum_{a=1,2}p_{a,h}(\alpha)\Delta_hK_a+o_L(1).
\end{equation*}
The initial sum is $o_L(1)$ as before. Substitution of the differences of $K_a$ in~\autoref{lem:lamantin-final-square} gives, including the remaining terms of $\Delta_h(q^2)$ at walls $1,2$,
\begin{equation*}
 L_h(\alpha)-2rX^2u+
                  \bigl(u^2+2u(p-r)\bigr)\chi^2 .
\end{equation*}
The terms $-2rX^2u$ sum to $\mathfrak a(v)^2\Pi_m(\alpha)/B_L^2+o_L(1)$ by~\eqref{eq:lamantin-second-reverse}, since only the later speed in each pair acquires the factor $\alpha_i\leq1$ and the errors were estimated absolutely. At wall $3$ the expansion gives~\eqref{eq:lamantin-terminal-third}.

The changes of $\vb^1$ yield
\begin{equation*}
 p_{1,h}(\alpha)-p_{2,h}(\alpha)
 =\vb^1(r_h)-\bigl(\vb^1(v)+\sigma_g(1-\alpha)u_m\bigr)
       +O_N(D_h^{-N}).
\end{equation*}
At the last exit $\vb^1(v)$ equals $-u_m/2$ or $(s_m^*+u_m)/2$ according as $g=1$ or $2$, to the same accuracy. Thus the parentheses give $z_*$. At the earlier exit the same calculation gives
\begin{equation*}
 u^2+2u(p-r)=
 \begin{cases}
  2|u|z_*+O_N(D_h^{-N}),& A_h=1,\\
  |u|(s_h^*-2z_*)+O_N(D_h^{-N}),& A_h=2 .
 \end{cases}
\end{equation*}
Walls $1,2$ preserve $\vb^1+\vb^2$, and wall $3$ changes it by $u_i<0$ to leading order. Thus $s_h^*\geq s_m^*-O_N(D_h^{-N})$ by summation. The free constraint and $\theta\leq\theta_*$ imply $0\leq 2z_*\leq s_m^*$ up to rapidly decreasing errors. Their total cost is $o_L(1)$ by the polynomial derivative bounds and logarithmic count.

We have $K_g(l_m)=P_-\chi_m/2$ and $u_m\chi_m=P_--B_--P_++B_+$ up to rapidly decreasing errors by~\eqref{eq:three-cancellations}. Substitution in the left side of~\eqref{eq:lamantin-terminal-identity} gives~\eqref{eq:lamantin-terminal-traces}.
\end{proof}

\paragraph{The size of the positive term.}
We compare the double sum with the mass preceding the current interval. Write $2^j\leq 2+v<2^{j+1}$. No smallness of the exit coefficient or probabilistic lower bound on the mass is needed.
\begin{lemma}[Comparison with the mass before the current interval]\label{lem:lamantin-terminal-size}
Under the geometric, velocity and mass comparisons of Corollary~\ref{cor:lamantin-square-alternative}, take any completed exit $v=r_m$ at wall $1$ or $2$ with $j\geq J$, using the common direction~\eqref{eq:lamantin-common-crossings} through that exit. Write $W=W(2^j,v)$ as in~\eqref{eq:lamantin-relaxed}. Uniformly for $1/2\leq\alpha\leq1$ one has
\bel{eq:lamantin-terminal-size}
 \Pi_m(\alpha)\lesssim W^2,\qquad
 W^2\lesssim B_L^2+\Pi_m(\alpha) .
\ee
Under the initial and transport bounds~\eqref{eq:lamantin-slope-normalization} and~\eqref{eq:lamantin-scale-bounds}, one consequently has
\bel{eq:lamantin-terminal-equivalence}
 q(t_0)^2+\frac{\mathfrak a(v)^2}{B_L^2}\Pi_m(\alpha)
 \asymp \frac{W^2}{B_L^2}.
\ee
\end{lemma}

\begin{proof}
Use the masses~\eqref{eq:lamantin-masses} over all $1\leq i\leq m$ with $A_i=1,2$, including the last reflection. Put $x_i=\sqrt{\widetilde t_i}|u_i|$ and $2^{k_i}\leq\widetilde t_i<2^{k_i+1}$. By~\eqref{eq:lamantin-common-speeds}, $e^{s_h}\asymp\sqrt{\widetilde t_h}/L$, $\lambda\asymp L^{-1}$ and the polynomial lower speed bound,
\begin{equation*}
 0\leq-\check u_h\widehat u_i
 =e^{2s_h}|\widehat u_h\widehat u_i|
 \lesssim 2^{-(k_i-k_h)/2} x_h x_i
 \qquad(h<i,\ A_h+A_i=3).
\end{equation*}
Sum at each difference $k_i-k_h$ using $2xy\leq x^2+y^2$. Each completed passage contributes a weighted integral comparable to $x_i$ over at most two successive intervals by~\autoref{lem:lamantin-continuous}. Hence
\begin{equation*}
 \Pi_m(\alpha)\lesssim\sum_{k\leq j} M_{2^k}^2
  \lesssim 1+\sum_{k\leq j} M_{2^k}^{\rm int}(v)^2 .
\end{equation*}
If the last integral mass is large, \eqref{eq:lamantin-growth-upper} requires a high visit with $h^2/A\geq h^3/A^2$ large. The preceding interval is full since $j_{\rm in}=o(J)$. The same ray has comparable height there by~\eqref{eq:lamantin-common-phase} and $|(\log h)'|\leq1$. Thus~\eqref{eq:lamantin-growth-lower} gives $M_{2^j}^{\rm int}(v)\lesssim 1+M_{2^{j-1}}^{\rm int}(v)$, proving the upper bound. In the converse direction each pair in the splitting argument of~\autoref{cor:lamantin-square-alternative} retains at least half its weight, so $W^2\lesssim B_L^2+1+j+\Pi_m(\alpha)$.

To absorb $j$, the segment from $P$ to $\Gamma(\tau(v))$ has length comparable to $j$ by~\eqref{eq:lamantin-common-phase} and $\log L=o(J)$. The chamber argument of~\autoref{lem:lamantin-common-word} identifies its crossings with~\eqref{eq:lamantin-common-crossings} on this single history. Since the mirror annihilates the ray position,
\bel{eq:lamantin-ray-pair}
 \nu_i=\bigl|w_{A_i}\cdot U^{(i-1)}\dot\Gamma(s_i)\bigr|
       =e^{s_i}|\widehat u_i|,\qquad
 -\check u_h\widehat u_i=e^{s_h-s_i}\nu_h\nu_i\quad(h<i).
\ee

Take $H$ large, above the initial compact set and in the region of vertical mirrors. In an excursion above $H$ reaching $2H$ with observed peak $A$, the length is at most $2\operatorname{arcosh}(A/H)$. In the half unit of phase before the peak, $h\asymp A$ and the horizontal displacement is $A\tanh(1/2)$. The alternating mirrors have spacing $1/2$ and crossing speed $\sqrt2 h/A$, so opposite types contribute at least $cA^2$ by~\eqref{eq:lamantin-ray-pair}. A final unfinished ascent, including a vertical ray, has length at most $\log(2h_{\rm end}/H)=O(\log(2+j))$ by the semicircle formula and the polynomial height bound used in~\eqref{eq:lamantin-speed-height}.

Elsewhere the folded height is at most $2H$. Let $D_H\geq1$ bound the truncated chamber diameter. Every interval of length $12D_H$ in one such piece contains at least eight interior crossings. Each four successive labels include $1$ and $2$ since the word is reduced, $1,3$ commute and $2,3$ generate a dihedral group of order six. At most one speed can be below a fixed $c_H>0$. Indeed after folding the starting point into the compact region only finitely many mirrors meet its closed $12D_H$-neighborhood. Two speeds tending to zero would make a limiting geodesic coincide with two distinct mirrors. One group of four thus contributes a fixed positive amount.

Take disjoint intervals of this length. The unused length is at most $12D_H$ per piece, and the number of pieces is bounded by one plus the number of excursions reaching $2H$. The pairs counted at the peaks and in these intervals are distinct. Since $\alpha_i\geq1/2$, we obtain
\bel{eq:lamantin-ray-length}
 j\lesssim 1+\Pi_m(\alpha)+\log(2+j).
\ee
Absorbing the logarithm proves~\eqref{eq:lamantin-terminal-size}. Now $|q(t_0)|=\mathfrak a(t_0)|\mathfrak w(t_0)|\asymp1$ and $\mathfrak a(v)\asymp1$ give~\eqref{eq:lamantin-terminal-equivalence} without a probability estimate for the preceding mass.
\end{proof}

\subsection{The ideal endpoint and the number of entrances}
\label{subsec:stopped-endpoint}

\paragraph{The ideal endpoint as a spatial coordinate up to the three stops.}
For positive volume we now use the three tests~\eqref{eq:lamantin-three-stops}. We give a spatial construction of the angular coordinate. It requires estimates for a single vacuum solution at a time. In particular we can estimate the geometric losses before comparing any two sets of initial data.

Take the box and the compact arc in Step~{\bf 1} of Theorem~\ref{thm:lamantin-infinite-dimension}, with $B_L=L$ and the logarithmic ridge law and switching level of~\eqref{eq:single-ridge-law}--\eqref{eq:common-switching}. We allow the preparation~\eqref{eq:lamantin-variable-slope} with $1/2\leq\nu\leq1$. On a vertical segment write $y=(y',u)$ and keep $y'$ and the projected datum fixed. We call the first and second lines of~\eqref{eq:lamantin-three-stops} the strict and the weaker tests, respectively. A history reaches a test level at the first equality. We also allow the following change in both lines. For a nondecreasing function $F$ of the dyadic time scale, with $1\leq F\leq F_{1/2}$, replace $\mathcal N_{1/2}$ by
\bel{eq:lamantin-spatial-count}
 \mathcal N_F(t)\coloneqq\max_B\frac{N_B(t)}{F(B)W(B,t)} .
\ee
The integrals and $W$ are those of~\eqref{eq:lamantin-integrals} and~\eqref{eq:lamantin-relaxed}. We use the following hypotheses on the developments of this datum.
\begin{enumerate}
\item On the doubled balls~\eqref{eq:elephant-radius} assume the nonlinear continuation, uniqueness and finite-time dependence in the first hypothesis of Theorem~\ref{thm:elephant-centers} up to the weaker tests. Assume strict initial margins throughout the box, $\rho^2\asymp2+t$ and $\partial_t\rho^2\asymp1$. The rolling bounds give polynomial bounds for the fields and their derivatives through the fixed orders used in the gap and direction estimates below.
\item Assume the free and single-wall estimates of Lemma~\ref{lem:lamantin-cusp-mass} and Step~{\bf 3} of Proposition~\ref{prop:lamantin-concentration} through these levels. For the latter use only the estimates for the solution and its first spatial derivatives, including the exponential bounds for the discarded forces and the time derivative of the protected coefficient with one spatial derivative.
\end{enumerate}
We refer to these two hypotheses as the spatial estimates on the stopped developments. They concern every center in the box for the given datum. Derivatives with respect to the parameters of the Gaussian preparation do not occur.

\begin{lemma}[Extension of the increments with a spatial cutoff]\label{lem:lamantin-spatial-cutoff}
Under the spatial estimates on the stopped developments, there is a real ideal endpoint $\xi(y',u)$ on the whole vertical segment, measurable also in the prepared variables for Borel data and observations. It satisfies
\bel{eq:lamantin-spatial-chart}
 c_0|u-\tilde u|\leq|\xi(y',u)-\xi(y',\tilde u)|
                  \leq C|u-\tilde u| .
\ee
If a center reaches an observation of radial scale $D$ up to and including the first strict contact, the ideal endpoint of its direction at entry into that scale differs from $\xi(y',u)$ by at most $C e^{-cD^{1/3}}$. The phase and counting estimates~\eqref{eq:lamantin-common-phase}--\eqref{eq:lamantin-growth-lower} apply through the observation with this endpoint.
\end{lemma}

\begin{proof}
\noindent{\bf 1.} \emph{The local derivatives.}
Use the dyadic radial intervals of Proposition~\ref{prop:lamantin-concentration}, starting the first at $t_0$. By compactness of the initial box and the initial normalization, take the first scale $D\asymp L$ common to the segment, with the initial radii in $[D,2D)$. On the relatively open subset of the segment reaching the end of an interval before any weaker contact, let $b_D$ be the increment of the ideal endpoint across the interval. Locally the fields at neighboring centers are restrictions of the same solution. Indeed on a finite slab the minimum radius is positive, and the domain of dependence argument of Theorem~\ref{thm:elephant-centers} identifies the solutions on their overlaps. At fixed time we therefore differentiate the fields at the center by $\partial_u$ in the spatial coordinates.

The calculation of~\eqref{eq:lamantin-direction-variation} with one spatial derivative costs only polynomial factors multiplying the exponential. In the unfolding the preceding matrices are locally constant between turns, and the expression~\eqref{eq:unfolded-incoming} is the same on the two sides of a turn. In passing to the ideal endpoint we also differentiate $P_y$. Terms from differentiating this smooth coordinate change in the time derivative contain a factor $\partial_t\omega$. At a moving radial end, the spatial derivative of its time equals $-\partial_u\rho^2/\partial_t\rho^2$, which is polynomially bounded. The lower endpoint of the first interval is fixed and contributes no time derivative. Integration on an interval of duration at most $CD^2$ gives the local estimate
\begin{equation*}
 |b_D|+|\partial_u b_D|\leq C e^{-cD^{1/3}} .
\end{equation*}
The directions stay in the coordinate chart since the absolute estimates are summable and the initial arc lies strictly inside it.

\vskip.2cm
\noindent{\bf 2.} \emph{Vanishing at the boundary of the observed set.}
Let $d_D$ be the minimum up to the final radius $2D$ of the three weaker gaps
\begin{equation*}
 m(\va)-3\fsub(\vatot)/2,\qquad 2\epsilon-\mathcal N_F,\qquad g_{9/10}.
\end{equation*}
Here we use the entire past from $t_0$. By~\eqref{eq:elephant-gap} and the separation between the two levels in the other tests, $d_D\geq a_D$ if all strict tests hold through that radius, where we can take $a_D=c_1/(1+\log D)$ with $c_1>0$ small. Indeed $2+t\lesssim D^2$ throughout and the separation in the coefficient test is at least a constant times $e^{-\hstop(t)}\asymp(1+\log(2+t))^{-1}$. The local Lipschitz constant of $d_D$ is at most $CD^p$ for a fixed $p$. Indeed parametrize the past by the interpolated squared radius from $\rho(t_0)^2$ to $(2D)^2$. Differentiating the time of each observation costs a polynomial. In~\eqref{eq:lamantin-integrals} the inverse of $\mu_A$ costs a polynomial on the support of the integrand. Moving across a dyadic boundary preserves the Lipschitz bound by continuity of the integrals. The factor $1/F(B)$ is at most one, and taking the extrema preserves the uniform bound.

At a boundary point outside the open subset a weaker contact must occur at or before radius $2D$, by finite continuation and strict radial increase. Along any sequence tending to that point from within the subset, the minima tend to zero. Indeed take a weaker gap vanishing at contact. By continuous dependence the upper limit of the minima is bounded by the value of this gap at each fixed interpolated radius strictly before contact. Letting that radius increase to the contact radius proves the claim, also for contact at $2D$. Define
\begin{equation*}
 \widetilde b_D\coloneqq b_D\min\{1,d_D/a_D\}
\end{equation*}
on the open subset and put $\widetilde b_D=0$ elsewhere. This function is continuous, with Lipschitz constant at most $C e^{-c'D^{1/3}}$ on each component, for some $c'>0$. For points on different components apply the bound from each point to the intervening boundary of its component. The sum of the two distances is at most the distance between the points. This proves the same bound on the entire segment, regardless of the number of components.

\vskip.2cm
\noindent{\bf 3.} \emph{The spatial coordinate.}
Add $\sum_D\widetilde b_D$ to the initial ideal endpoint. Its initial derivative in $u$ is separated from zero by the regularity of the arc, the factor $\nu\geq1/2$ and the spatial approximation in the preparation. The sum of the Lipschitz constants is $o_L(1)$. This proves~\eqref{eq:lamantin-spatial-chart}, and the formula is measurable since the minima can be taken over rational values of the interpolation parameter and the series converges uniformly. At a reached observation all completed earlier increments are unchanged. The tail starting with its own interval is $O(e^{-c'D^{1/3}})$. On earlier radial scales this error is smaller than the corresponding exponential bound there. The change of direction in Step~{\bf 1} of Theorem~\ref{thm:lamantin-infinite-dimension} thus gives the comparison through the observation.
\end{proof}

\paragraph{Restrictions on the endpoint imposed once for all times.}
A bound for the sum of all losses need not be small at a fixed $L$. We first choose a set of positive volume on which neither geometric test can stop the evolution. Within this same set we retain positive volume up to every finite time under the original count. We can then estimate the fraction lost in each successive group of time intervals. In particular the constants in the final estimate at an entrance can depend on $L$.

Let $\mu_K$ denote normalized reference volume on the box $K$. Use the preparation of Proposition~\ref{prop:lamantin-direction} with $B_L=L$ and the box of Theorem~\ref{thm:lamantin-infinite-dimension}. Take the spatial estimates preceding Lemma~\ref{lem:lamantin-spatial-cutoff} with $F=F_{1/2}$ in~\eqref{eq:lamantin-three-stops}. For an entrance $l_i$ put $k_i=\lfloor\log_2(2+l_i)\rfloor$. For a positive integer $N$ we group the indices $N\leq k_i<2N$. Write $\ell(N)=1+\log(1+N)$. A center is observed only through its first strict contact. The construction of its endpoint in~\eqref{eq:lamantin-spatial-chart} applies everywhere, even after such a contact.

\begin{proposition}[A set of centers avoiding both geometric levels]\label{prop:lamantin-one-set}
In spatial dimension $3$, take $1<s_{\rm seed}<s<2$, $\beta>2$ and the preceding hypotheses for the vacuum development of a fixed prepared datum $q$ in the billiard-time gauge. For all sufficiently large $L$ one can choose a Borel set $G(q)\subset K$ with the following properties.
\begin{itemize}
\item No center in $G(q)$ has a first strict contact with the ridge or count level in~\eqref{eq:lamantin-three-stops}, even in a tie. Its normalized spatial volume satisfies $\mu_K(G(q))\geq c>0$.
\item At the reached entrances on this set one has
\bel{eq:lamantin-one-count}
 \begin{aligned}
 \#\{i:N\leq k_i<2N\}&\leq C N\ell(N)^3,\\
 W(2^N,l_i)&\geq c\,N/\ell(N)^{1/8}
      \qquad(N\leq k_i<2N)
 \end{aligned}
 \qquad(N\geq C_1L).
\ee
The bounds include the entrance of an unfinished passage. The second uses only the mass accumulated before the entire group starts.
\item Let $G_N^0(q)$ consist of the centers in $G(q)$ satisfying the two original strict tests~\eqref{eq:lamantin-stops} through $2+t=2^{2N}$. With the original continuation and initial margins of Proposition~\ref{prop:lamantin-concentration}, for $N\geq C_1L$ one has
\bel{eq:lamantin-one-floor}
 \mu_K(G_N^0(q))\geq c(1+N/L)^{-P}
\ee
for a fixed $P>0$. With the Borel observations of~\autoref{lem:lamantin-spatial-cutoff}, the sets $G(q)$ can be chosen jointly measurable in the preparation and the center.
\end{itemize}
\end{proposition}

The last estimate concerns the intersection with the same set $G(q)$ even for arbitrarily large $N$. An absolute estimate on the volume excluded by the geometric tests would not imply it.

\begin{proof}
\noindent{\bf 1.} \emph{Conditions on each block.}
On each vertical segment use the coordinate of Lemma~\ref{lem:lamantin-spatial-cutoff} and the same fixed cylinder $I$ as in Step~{\bf 1} of Theorem~\ref{thm:lamantin-infinite-dimension}, shrinking the box and cylinder at the outset if necessary. Restrict $\xi$ to $I$ and let $i$ denote the absolute digit index, distinct from the rank of a reflection. After its prefix take the blocks of $\lceil R\rceil$ digits with $R=2^h L$, $h\geq0$. Write $\lambda_R=1+\log R$. In every block $\mathcal B_R$ impose
\bel{eq:lamantin-one-digits}
 \begin{aligned}
 a_i&\leq\min\{R\lambda_R^{9/8},\ \delta(\log L+i)^{\beta/2}\},
        && i\in\mathcal B_R,\\
 \max_{i\text{ in the second half of }\mathcal B_R}a_i
       &\geq R/\lambda_R^{1/8},&
 \sum_{i\in\mathcal B_R} a_i&\leq R\lambda_R^3,\\
 \sum_{i\in\mathcal B_R}\log(1+a_i)&\leq C_2 R .
 \end{aligned}
\ee
In the first block also require $a_i\leq\delta L$ for $i<\sqrt L$. Here $\delta$ is as small as in~\eqref{eq:lamantin-digit-blocks} and $C_2$ is large. Conditional on any prefix through the preceding block, the excluded fraction of ordinary length in the unrestricted cylinder of this prefix is bounded by
\begin{equation*}
 e_R=C_\delta\Bigl(\lambda_R^{-9/8}+e^{-c\lambda_R^{1/8}}
       +\lambda_R^{-2}+e^{-cR}
       +\sum_{i\in\mathcal B_R}(\log L+i)^{-\beta/2}
       +\mathbf 1_{\{R=L\}}L^{-1/2}\Bigr).
\end{equation*}
Indeed the two digit tails in~\eqref{eq:lamantin-digit-tail} give the individual restrictions and, by iteration, the bound for a missing large digit. The expectation of a digit truncated at $R\lambda_R^{9/8}$ is $O(\lambda_R)$, which gives the third term by Markov's inequality. For the logarithms iterate the conditional moment bound on $(1+a_i)^{1/2}$ used in Lemma~\ref{lem:26-mass-tail}. We have $\sum_{h\geq0}e_{2^hL}=o_L(1)$.

\vskip.2cm
\noindent{\bf 2.} \emph{Exclusion of a first geometric contact.}
We remove the vertex neighborhoods of Step~{\bf 4} of Theorem~\ref{thm:lamantin-infinite-dimension} with the present endpoint map. Define $G(q)$ by these exclusions and the digit restrictions of Step~{\bf 1}. We omit the rational endpoints. The ridge exclusion follows from the individual height bound in~\eqref{eq:lamantin-one-digits} and the vertex construction. Only the comparison up to a putative first contact is used.

Suppose that the count reaches its level during a visit of digit $i$ in $\mathcal B_R$. In the first block $W\geq L$. In each later block the prescribed peak in the preceding block gives $W\gtrsim R/\lambda_R^{1/8}$ by~\eqref{eq:lamantin-growth-lower}, as in the proof of~\eqref{eq:lamantin-digit-blocks}. In fact such a peak is separated from a high visit of the next block by at least the phase needed to descend to bounded height. If $i<\sqrt L$, the bound $N_B\lesssim1+a_i$ excludes contact by the choice of $\delta$. Otherwise $\log(1+i)\gtrsim\lambda_R$. At contact the inequalities $\epsilon F_{1/2}(B)W\lesssim h^2/A$ and $W\gtrsim h^3/A^2$ from the preceding full interval give $h\lesssim_\epsilon A/F_{1/2}(B)$. Since $A\lesssim1+a_i$ and $\log(1+\log B)\gtrsim\lambda_R$ by~\autoref{lem:lamantin-height}, we obtain
\begin{equation*}
 a_i\gtrsim_\epsilon (R/\lambda_R^{1/8}) F_{1/2}(B)^3
 \gtrsim_\epsilon R\lambda_R^{11/8}.
\end{equation*}
Here we used the two simultaneous bounds $W\gtrsim\max\{R/\lambda_R^{1/8},h^3/A^2\}$, from the earlier block and the preceding time interval in the present visit, respectively. The result contradicts the upper bound in~\eqref{eq:lamantin-one-digits}. Bounded heights and the initial prefix cannot give contact.

\vskip.2cm
\noindent{\bf 3.} \emph{The number of entrances and the preceding mass.}
Use a single comparison ray up to the last reached observation under consideration. Through time index $2N$ the phase is at most $CN$ for $N\geq C_1L$, so high visits have digit index at most $C'N$. In a given visit of peak height $A$, the sum of the contributions $h^2/A$ over dyadic time intervals is at most $CA$. Indeed $h^2/A=A/\cosh^2(\tau-\tau_{\rm peak})$, and full intervals have phase length bounded above and below by~\eqref{eq:lamantin-common-phase}. On each interval with a high visit we use~\eqref{eq:lamantin-growth-upper} at one such point. The count comparison~\eqref{eq:lamantin-count-compare} adds only $O(N)$ in total. Summing the digit sums in~\eqref{eq:lamantin-one-digits} proves the first bound of~\eqref{eq:lamantin-one-count}.

At the beginning of time interval $N$, if reached, the phase is at least $c_3N$ for $C_1$ large. Choose a block with $c_4N/2\leq R\leq c_4N$, where $c_4$ is sufficiently small and $C_1$ is increased if necessary. Indeed at $2+t=2^N$ the phase is $(N/2)\log 2-\log L+O(1)$. The continued fraction denominators satisfy $q_i\leq\prod_{h\leq i}(1+a_h)$, so their logarithms through the chosen block are $O(R)$ by summing the geometric sequence of block sizes. By~\eqref{eq:lamantin-time-peak} and the bound on the sums of logarithms, the prescribed large digit of this block has its peak before phase $c_3N/2$. Its phase tends to infinity with $L$. A complete earlier interval contains the peak, where~\eqref{eq:lamantin-growth-lower} gives the second bound of~\eqref{eq:lamantin-one-count}.

\vskip.2cm
\noindent{\bf 4.} \emph{Volume at every finite stage inside the fixed set.}
For a given $N$ impose also~\eqref{eq:lamantin-digit-blocks} up to the end of the block covering depth $\lceil C_5N\rceil$. It suffices to take $C_5$ larger than the constant in Step~{\bf 3} for the original count to hold strictly through $2+t=2^{2N}$. Indeed the proof in Step~{\bf 2} of Theorem~\ref{thm:lamantin-infinite-dimension} uses only the restrictions on the current and preceding blocks. Until a possible original contact, uniqueness gives the same history for both counts and Corollary~\ref{cor:lamantin-first} excludes a coefficient contact.

Use conditional length normalized at the end of every block, with both restrictions in the first $b$ blocks and just~\eqref{eq:lamantin-one-digits} and the extra first-block restriction afterwards. The successive normalizing probabilities are at least $\pi_*-e_R\geq\pi_*/2$ through block $b$ and $1-e_R$ thereafter, by~\eqref{eq:lamantin-block-cost} and Step~{\bf 1}. Their tail product is bounded below by $1/2$ for large $L$. The resulting measure is therefore dominated on $I$ by normalized length times $2(2/\pi_*)^b$, first on cylinders and then on Borel sets.

For the vertex exclusions use the local estimate~\eqref{eq:lamantin-block-cost} with $\pi_*/2$ in place of $\pi_*$. The intermediate cylinders used for~\eqref{eq:lamantin-vertex-cost} still have length at least $c e^{-d}$ at distance index $d$. Indeed when a block fits before depth $c_6d/\log(3+d)$, its digits are at most $C(1+d)^2$ by~\eqref{eq:lamantin-one-digits}. Decreasing $c_6$ in the denominator estimate suffices. The same covering argument thus excludes mass $o_L(1)$ uniformly in $b$. The remaining length in $I$ is thus at least $(|I|/4)(\pi_*/2)^b$. This auxiliary choice of endpoint measure estimates a length only. The initial law stays fixed. Since $b\leq C+C\log(1+N/L)$, the remaining length gives~\eqref{eq:lamantin-one-floor} by~\eqref{eq:lamantin-spatial-chart} and integration in $y'$. Taking $b=0$ gives the lower bound for $G(q)$ alone. All tests are countable Borel conditions on the spatial coordinate and initial point. For the vertices one can use the actual bearing inequalities before enlarging to cylinders for the estimate.
\end{proof}

\subsection{The measure of small incoming values under one initial law}
\label{subsec:lamantin-one-law}

\paragraph{A signed quantity evaluated before the passage.}
At an entrance to wall $g=A_i\in\{1,2\}$ let $E_i=\ve_3(l_i)$ and use $\chi_i$ in~\eqref{eq:three-source-terms}. The spatial derivative of $u_i$ is taken at fixed time. For $N\leq k_i<2N$ we fix the mass at the beginning of the group and put
\bel{eq:lamantin-one-value}
 R_N^{\rm in}=\frac{W(2^N,l_i)}{L},\qquad
 Z_i^{\rm in}=\frac{1}{\sqrt{R_N^{\rm in}}}
 \Bigl(C_{3-g}(l_i)+\frac{E_i u_i-u_i\chi_i}{2C_g(l_i)}\Bigr).
\ee
On each history the value of $W(2^N,l_i)$ is independent of the chosen entrance in the group. In the correction we divide only by the active coefficient. The two differentiated terms are kept together. Previous returns to wall $3$ enter through the actual fields at $l_i$.

\begin{lemma}[Size of the interval to be tested at entry]\label{lem:lamantin-one-value}
Under the hypotheses of Proposition~\ref{prop:lamantin-one-set}, assume the transfers~\eqref{eq:three-transfer-table}--\eqref{eq:three-cancellations} at the center, with rapidly decreasing errors, polynomial bounds and the incoming active margin. On $G(q)$, at any completed reflection at $g=1,2$ with $N\leq k_i<2N$ and $N\geq C_1L$, one has
\bel{eq:lamantin-one-approx}
 Z_i^{\rm in}=\frac{Z_i^+}{\sqrt{R_N^{\rm in}}}
               +O_a(2^{-aN})\qquad(a>0).
\ee
Consequently the small exit~\eqref{eq:lamantin-small-exit} requires
\bel{eq:lamantin-one-band}
 |Z_i^{\rm in}|\leq d_N,\qquad
 d_N=C_*\sqrt L\,N^{-3/2}\ell(N)^{1/16}
\ee
with $C_*$ uniform.
\end{lemma}

\begin{proof}
At walls $1,2$ the change of $E(2\vbtot+\vb^1)$ is $E_i u_i$ up to rapidly decreasing errors. By the cancellation for the corrected product, the change of $ST/2$ is therefore $E_i u_i-u_i\chi_i$ to this accuracy. Since $ST/2=2C_g C_{3-g}$ and $C_g$ is protected, division by $2C_g(l_i)$ proves~\eqref{eq:lamantin-one-approx}. The factor from this division is polynomial and $R_N^{\rm in}\geq1$. On a small exit we have $|Z_i^+|\lesssim N^{-1}$ even if the exit is in the next time interval. The lower bound for $W$ in~\eqref{eq:lamantin-one-count} now gives~\eqref{eq:lamantin-one-band}.
\end{proof}

\paragraph{The measure on the incoming values.}
Choose $L$ once. Use the auxiliary probability mixture of Proposition~\ref{prop:lamantin-direction} and normalized reference volume on $K$, independently, and call the resulting measure $\mu$. All the following integrals use this measure. Keep the measurable set $G$ given by $x_*\in G(q)$. Among exits completed before or at the first strict contact mark the first one satisfying~\eqref{eq:lamantin-small-exit}, if there is one. Assign it the time index of its entrance. In this subsection $S_N,f_N$ and $\eta_N$ refer only to this marking rule. In~\eqref{eq:three-stopped-relative} the additional derivative test can stop the list earlier. For dyadic integers $N\geq C_1L$ put
\bel{eq:lamantin-one-alive}
 S_N=\{(q,x_*)\in G:\text{no marked exit has entrance index less than }N\},
 \qquad f_N=\mu(S_N).
\ee
Here the initial variable includes the preparation whenever necessary. At a center in $S_N$ list the reached entrances to walls $1,2$ with $N\leq k_i<2N$ and no earlier marked exit. Denote the list by $\mathcal I_N$. It includes the entrance of the marked passage if in this range. An entrance can be included without observing its exit. For a Borel set $J'\subset\mathbb R$ introduce the finite measure
\bel{eq:lamantin-one-measure}
 \eta_N(J')=\int_{S_N}\sum_{i\in\mathcal I_N}
                \mathbf 1_{\{Z_i^{\rm in}\in J'\}}\,d\mu .
\ee
In particular $\eta_N$ counts every available entrance up to the mark. There is no restriction on the size or sign of the outgoing coefficient in the definition of the integrand at that entrance.

\begin{theorem}[A sufficient estimate for positive volume under one law]\label{thm:lamantin-one-law}
In spatial dimension $3$, let $1<s_{\rm seed}<s<2$, $\beta>2$ and use the projected vacuum data, box $K$, doubled balls, billiard-time gauge and tests of Proposition~\ref{prop:lamantin-one-set} for one sufficiently large fixed $L$. Assume the following conditions.
\begin{enumerate}
\item Assume the spatial estimates of Lemma~\ref{lem:lamantin-spatial-cutoff}, the original continuation and margins of Proposition~\ref{prop:lamantin-concentration}, and the transfers of Lemma~\ref{lem:lamantin-one-value}. Require detection of a first coefficient contact by~\eqref{eq:lamantin-small-exit}, including a contact during an unfinished passage. Use jointly Borel observations and consistent developments agreeing on overlaps.
\item For some $2/3<p\leq1$ and $0\leq\gamma<3p/2-1$, assume that for all sufficiently large dyadic $N$ one has
\bel{eq:lamantin-one-test}
 \eta_N([-d_N,d_N])\leq C_L N^\gamma d_N^p\,\eta_N(\mathbb R).
\ee
Here $d_N$ is given by~\eqref{eq:lamantin-one-band}. The constant and the starting index may depend on $L$.
\end{enumerate}
Then there is a single original conditioned Gaussian law for which, with positive probability, the projected datum has a positive reference volume of centers in $K$ passing all three strict tests for every $t\geq t_0$. Under the tube and momentum hypotheses of Proposition~\ref{prop:liouville-surviving-centers} one obtains positive Liouville volume with limiting covector norm at most one. Under the additional geometric hypotheses of Theorem~\ref{thm:elephant-observers} the selected observers reach the singularity in finite proper time, with unbounded Kretschmann scalar and infinitely many gravitational bounces.
\end{theorem}

The estimate~\eqref{eq:lamantin-one-test} concerns a signed expression at the entrances. It is an additional hypothesis. The normalizing mass on the right is the integral of the number of reached entrances, which may decrease relative to the count on a full time interval. One must retain this factor when using the initial law.

\begin{proof}
\noindent{\bf 1.} \emph{Positivity at each finite stage.}
For a center in $G_N^0(q)$ the uniform lower bound~\eqref{eq:lamantin-contact-time} excludes a marked exit with entrance index less than $N$. Indeed the duration estimate in Lemma~\ref{lem:lamantin-continuous} puts its exit before $2+t=2^{2N}$ and the initial time is large. Thus~\eqref{eq:lamantin-one-floor} gives
\begin{equation*}
 f_N\geq c(1+N/L)^{-P}>0 .
\end{equation*}
This permits an arbitrarily late finite starting index in~\eqref{eq:lamantin-one-test} without changing the measure.

\bse
\vskip.2cm
\noindent{\bf 2.} \emph{The relative loss from one group to the next.}
On $S_N\setminus S_{2N}$ exactly one marked exit has its entrance in the list. Its value satisfies~\eqref{eq:lamantin-one-band}. Counting that entrance and using~\eqref{eq:lamantin-one-count} gives
\bel{eq:lamantin-one-loss}
 0\leq f_N-f_{2N}\leq\eta_N([-d_N,d_N]),\qquad
 \eta_N(\mathbb R)\leq C N\ell(N)^3 f_N .
\ee
Put $\sigma=3p/2-1-\gamma>0$. By~\eqref{eq:lamantin-one-test} we obtain
\bel{eq:lamantin-one-relative}
 f_{2N}\geq(1-a_N)f_N,\qquad
 a_N=C'_L N^{-\sigma}\ell(N)^{3+p/16}.
\ee
\ese
The series of $a_N$ over dyadic indices converges for the chosen $L$. Take $N_0$ so large that the estimate holds and $a_N\leq1/2$ thereafter. Continuity from above and $\log(1-x)\geq-2x$ on $[0,1/2]$ yield
\bel{eq:lamantin-one-positive}
 \mu\Bigl(\bigcap_{h\geq0} S_{2^hN_0}\Bigr)
 \geq c(1+N_0/L)^{-P}
       \exp\Bigl(-2\sum_{h\geq0}a_{2^hN_0}\Bigr)>0 .
\ee

\vskip.2cm
\noindent{\bf 3.} \emph{One law up to the singularity.}
The intersection in~\eqref{eq:lamantin-one-positive} has no marked exit. Detection excludes a first coefficient contact, and~\autoref{prop:lamantin-one-set} excludes the other two contacts. Continuation rules out every remaining finite endpoint. Let $E(q)$ be the centers passing the three strict tests at all finite times. This Borel event can be tested by strict positive minima of the gaps on successive compact time intervals. If $\omega$ denotes the preparation and $q(\omega)$ its projection, then
\bel{eq:lamantin-one-intrinsic}
 \bigcap_{h\geq0}S_{2^hN_0}
 \subset \{(\omega,x_*):x_*\in E(q(\omega))\}.
\ee
The set on the right depends on the preparation only through the datum. Fubini's theorem gives positive probability of $\mu_K(E(q))>0$ under the mixture. One component gives positive probability, and absolute continuity after projection transfers this event to its original conditioned law as in~\autoref{thm:elephant-centers}. This step requires no transfer of the auxiliary restrictions defining $G$. A countable union over positive fractions tending to zero gives a fixed positive fraction. For each such datum take a compact subset of $E(q)$ of positive volume in the box. Under the stated tube and momentum hypotheses,~\autoref{prop:liouville-surviving-centers} with $M=1$ gives the Liouville conclusion. The geometric conclusions follow from the observer construction in~\autoref{thm:elephant-observers}.
\end{proof}

\subsection{Comparison in the outgoing chamber}
\label{subsec:lamantin-chamber-selection}

\paragraph{The affine term in the endpoint coordinate.}
We unfold the chamber just after the reflection. The velocity contribution to the product has a positive slope in the endpoint coordinate. We sum the inverse slopes over the chambers reached on a fixed spatial segment.

We use the first hypothesis of Theorem~\ref{thm:lamantin-one-law} with $B_L=L$, the set $G$ of Proposition~\ref{prop:lamantin-one-set} and the endpoint of Lemma~\ref{lem:lamantin-spatial-cutoff}. We use the free velocity comparison and transverse transport of Lemma~\ref{lem:lamantin-transport-scale} through the entrances under consideration. Keep the datum and the first two spatial coordinates fixed. In the cylinder $I$ of~\eqref{eq:lamantin-one-digits} we use $\xi$ itself to label a center. All lengths in this subsection are in this coordinate unless specified otherwise.

For an entrance $i$ to wall $g=1,2$ in the list $\mathcal I_N$ of~\eqref{eq:lamantin-one-measure}, with $N\leq k_i<2N$, write
\bel{eq:lamantin-local-prediction}
 A_i^-=C_g(l_i),\qquad
 V_i=2C_1(l_i)C_2(l_i)+E_i u_i-u_i\chi_i,\qquad
 Z_i=\frac{V_i}{2A_i^-}.
\ee
Here $E_i=\ve_3(l_i)$ acts at fixed time and $\chi_i$ is given by~\eqref{eq:three-source-terms}. Thus $Z_i=\sqrt{R_N^{\rm in}}\,Z_i^{\rm in}$ in the notation of~\eqref{eq:lamantin-one-value}. At every marked entrance the unnormalized transfer in the proof of Lemma~\ref{lem:lamantin-one-value} gives
\bel{eq:lamantin-local-strip}
 |Z_i|\leq b_N,\qquad b_N=C_0/N,
\ee
with $C_0$ uniform, since the transfer error is rapidly decreasing in $2+l_i$.

Recall $h(v)=2v_{\rm tot}+v^1$ from~\eqref{eq:lamantin-eta-derivative}. Its components are $(3,2,2)$. The inverse form on covectors gives squared norm $3^2+2^2+2^2-(3+2+2)^2/2=-15/2$. Write $h=-\kappa_0 G(O,\cdot)$ with $\kappa_0=\sqrt{15/2}$ and $O$ on the future unit hyperboloid. In the upper half-plane coordinates~\eqref{eq:triangle-upper-half} let $(X_U,Y_U)$ denote the point $U^{-1}O$. The null vector
\begin{equation*}
 k(t)=\frac{1}{\sqrt2}(t,1-t,t^2-t)
\end{equation*}
satisfies $G(k',k')=1$ and $G(k,k')=0$. Substitution of the unit point $k(X_U)/Y_U+(0,0,Y_U/\sqrt2)$ gives
\bel{eq:lamantin-point-affine}
 h(Uk(t))=\kappa_0\frac{(t-X_U)^2+Y_U^2}{2Y_U},
 \qquad h(Uk'(t))=\kappa_0\frac{t-X_U}{Y_U}.
\ee

For a reflection completed through the observation let $U_-$ be the preceding matrix and set $U=r_g U_-$. Put
\bel{eq:lamantin-point-data}
 \begin{aligned}
 \alpha_i&=G\bigl(U_-^{-1}E_i\vb(l_i),k'(\xi)\bigr),\\
 D_i^{\rm in}&=\frac{Q(l_i)/2-u_i\chi_i}{\kappa_0\alpha_i},
 \qquad
 B_i^{\rm in}=\frac{2 A_i^-}{\kappa_0\alpha_i}.
 \end{aligned}
\ee
Here $Q=ST-2\ve_3h(\vb)$. Earlier changes at wall $3$ are included in $E_i$ and $Q(l_i)$.

\begin{proposition}[The velocity term in a fixed outgoing chamber]\label{prop:lamantin-point-affine}
In dimension three, under the preceding stopped estimates in the billiard-time gauge, one has $|\alpha_i|\asymp L^{-1}$ and, for $N\leq k_i<2N$ sufficiently late,
\bel{eq:lamantin-point-identity}
 B_i^{\rm in} Z_i
   =D_i^{\rm in}+\frac{\xi-X_U}{Y_U}+O_L(e^{-cN}).
\ee
Here $Z_i$ is the prediction~\eqref{eq:lamantin-local-prediction}. The constants are uniform on the reached set, including at a first marked exit.
\end{proposition}

\begin{proof}
\noindent{\bf 1.} \emph{Position of the chamber.}
Write $d=\rho(r_i)$ and $j=k_i$. We have $d\asymp 2^{j/2}$ by the duration and radial estimates. At the exit the folded unit point has total component bounded by a fixed power of $1+j$ by the ridge bound. Its distance from $O$ is therefore $O(\log(2+j))$, by the hyperbolic distance formula. By the phase comparison~\eqref{eq:lamantin-common-phase}, $U^{-1}O$ is within this distance, up to a constant, of the ray at parameter $\log(d/L)+O(1)$. We may take the endpoint $\xi$ by the exponential accuracy of the spatial chart. The base point ranges over a compact set and $\xi$ over a bounded interval. At this parameter the height of the ray is comparable to $L/d$ and its horizontal distance from $\xi$ is $O((L/d)^2)$. The upper half-plane distance formula thus gives, for some fixed $a>0$,
\bel{eq:lamantin-point-range}
 N^{-a}L/d\lesssim Y_U\lesssim N^a L/d,
 \qquad |\xi-X_U|\lesssim N^a Y_U .
\ee
We increase $a$ if necessary. In particular $h(Uk(\xi))=O_L(e^{-cN})$ by~\eqref{eq:lamantin-point-affine}. Also the Euclidean operator norm of $U$ is polynomial in $d$, since its displacement of $O$ is $O(\log d)$.

\vskip.2cm
\noindent{\bf 2.} \emph{The two velocity components.}
The normalized null vector $P+\omega_D$ of the comparison at entry is a bounded positive multiple of $k(\xi)$, up to rapidly decreasing errors, with the multiplier bounded away from zero. This follows from the spatial chart and compactness of the base points. The transverse unit vector in Step~{\bf 3} of Lemma~\ref{lem:lamantin-transport-scale} is therefore $\pm k'(\xi)$ plus a bounded multiple of $k(\xi)$ to the same accuracy. Indeed the plane perpendicular to $k(\xi)$ is spanned by these two vectors. The decomposition in that step and~\eqref{eq:lamantin-scale-bounds} yield $|\alpha_i|\asymp L^{-1}$ and, for every fixed $m$,
\begin{equation*}
 U_-^{-1}E_i\vb(l_i)=\alpha_i k'(\xi)+b_i k(\xi)+O_m(d^{-m}),
 \qquad |b_i|\lesssim L^{-1}.
\end{equation*}
At the coupled walls the algebraic identity $h(r_g v)=h(v)+w_g\cdot v$ gives exactly
\begin{equation*}
 V_i=Q(l_i)/2-u_i\chi_i+h\bigl(U U_-^{-1}E_i\vb(l_i)\bigr).
\end{equation*}
We apply~\eqref{eq:lamantin-point-affine} to the two components and divide by $\kappa_0\alpha_i$. The parallel component and the transported error give the remainder in~\eqref{eq:lamantin-point-identity}.
\end{proof}

\paragraph{Summing the inverse slopes.}

\begin{lemma}[The total height of the relevant chambers]\label{lem:lamantin-point-packing}
Use the chambers of Proposition~\ref{prop:lamantin-point-affine} for one fixed segment. For small fixed $\epsilon_0>0$ let $J\subset I$ be any retained cylinder at the last block end of depth at most $\epsilon_0 N$ after the prefix of $I$, using $I$ if necessary. Let $\mathcal U_N(J)$ consist of the distinct matrices of first marks in the group with endpoint in $J$. Then one has
\bel{eq:lamantin-point-packing}
 \sum_{U\in\mathcal U_N(J)}Y_U\leq C N |J|
\ee
for all sufficiently large $N$ at fixed $L$. The same bound holds on including any completed reflections with entrances from the list $\mathcal I_N$ on this cylinder.
\end{lemma}

\begin{proof}
By~\eqref{eq:lamantin-point-range}, $e^{-C_1N}\leq Y_U\leq e^{-c_1N}$ for large $N$. The denominator of a convergent grows by a factor at most $1+a_i$ per digit. Summing the last bound of~\eqref{eq:lamantin-one-digits} over the blocks gives $|J|\geq c_I e^{-C_2\epsilon_0N}$. Take $C_2\epsilon_0<c_1/2$. For $r\leq Y_U<2r$, all $X_U$ then lie in an enlargement of $J$ of length $O(|J|)$. Proper discontinuity of the triangle group gives uniform separation of distinct orbit points and finite multiplicity. Disjoint hyperbolic balls of fixed small radius around the distinct points lie at heights comparable to $r$ over an interval of length $O(|J|)$. Integration of $dx\,dy/y^2$ bounds their number by $C|J|/r$. The $O(N)$ dyadic ranges each contribute $O(|J|)$.
\end{proof}

\paragraph{One finite restriction for all subsequent groups.}
We use the finite restriction in Step~{\bf 4} of Proposition~\ref{prop:lamantin-one-set}. Fix a large dyadic $N_0$ and let $b$ be the number of blocks through the end of the block covering depth $\lceil C_5 N_0\rceil$ there. On $I$ use normalized conditional length in successive blocks with both digit restrictions through block $b$ and only~\eqref{eq:lamantin-one-digits} thereafter, including the extra initial restriction. Write $\sigma_b$ for this auxiliary probability before the vertex exclusions. It only estimates lengths on a vertical segment. The datum remains fixed.

By the proof of that proposition, the measure $\sigma_b$ is dominated by $C(2/\pi_*)^b$ times normalized length. For each segment it assigns mass at least $3/4$ to endpoints in $G$ with no mark of index $k_i<N_0$, for $L$ sufficiently large. Indeed the vertex loss is $o_L(1)$ uniformly in $b$, and the original count through $2+t=2^{2N_0}$ excludes such marks by~\eqref{eq:lamantin-contact-time} and the duration estimate. This uses the original continuation assumptions only up to the stated finite time. We keep this $\sigma_b$ for every $N\geq N_0$.

\begin{lemma}[Cost of short sets of endpoints]\label{lem:lamantin-point-cost}
On the same segment, for each dyadic $N\geq N_0$ and each $U$, let $M_{N,U}$ be a subset of the endpoints first marked in that group and chamber. Assume the completed measurability of these sets. If $\operatorname{diam} M_{N,U}\leq t_N Y_U$ for all $U$, with $t_N\geq0$, then
\bel{eq:lamantin-point-cost}
 \sigma_b\Bigl(\bigcup_U M_{N,U}\Bigr)\leq C N t_N .
\ee
The constant is independent of $N_0$, the datum and the segment. It suffices to have the diameter bound separately in each cylinder $J$ of Lemma~\ref{lem:lamantin-point-packing}.
\end{lemma}

\begin{proof}
Take $N_0$ large enough compared with $L$. Conditional on a retained $J$, every measurable $B\subset J$ satisfies
\begin{equation*}
 \sigma_b(B\mid J)\leq C |B|/|J| .
\end{equation*}
In fact the number of remaining blocks with both restrictions is bounded by a constant depending only on $C_5$ and $\epsilon_0$. This follows from geometric growth of the block depths and $N\geq N_0$. Each of these blocks has normalizing probability at least $\pi_*/2$. All remaining normalizing probabilities have product at least $1/2$ by the summable bounds for $e_R$ after~\eqref{eq:lamantin-one-digits}. The ratios of lengths telescope as in~\eqref{eq:lamantin-block-cost}. This proves the bound first on finite unions of cylinders and then on measurable sets by domination. Consequently the conditional cost is at most
\begin{equation*}
 \frac{Ct_N}{|J|}\sum_{U\in\mathcal U_N(J)}Y_U\leq C' N t_N
\end{equation*}
by~\eqref{eq:lamantin-point-packing}. Averaging in $J$ proves the claim.
\end{proof}

\paragraph{Two passages at wall $2$ separated by wall $3$.}
Take consecutive indices $a,j,c$ with walls $2,3,2$. In this paragraph set $P_h=(ST)(l_h)/2$, $v_h=-u_h>0$ and $x_h=E_hu_h$ at fixed time. With $U_0$ the matrix just before $a$, define
\bel{eq:lamantin-point-weights}
 \lambda=\frac{v_a}{v_a+v_c},\qquad \theta=1-\lambda,\qquad
 \omega=\frac{v_a v_c}{v_a+v_c},\qquad
 e_{ac}=P_c-P_a-x_a-v_a\chi_a .
\ee
The remainder $e_{ac}$ includes the change of the product at wall $3$. We retain it in the formula.

\begin{proposition}[A signed term at the return through wall $3$]\label{prop:lamantin-point-return}
Under Proposition~\ref{prop:lamantin-point-affine}, consider a completed return $2,3,2$ with $N\leq k_c<2N$ in a stopped three-dimensional development. Use the free comparison~\eqref{eq:lamantin-common-speeds} and the transverse transport~\eqref{eq:lamantin-scale-bounds} with the direction at the last observation on this return. For $N$ sufficiently large one has
\bel{eq:lamantin-point-return}
 \begin{aligned}
 \lambda V_c
  &=P_c-\theta P_a-\theta e_{ac}
        +\omega(\chi_c-\chi_a)+\lambda x_c-\theta x_a,\\
 \lambda x_c-\theta x_a
  &=\det(U_0)\,\alpha_c\sqrt{2(1-\lambda\theta)}
          +O_L(e^{-c_1 N}).
 \end{aligned}
\ee
In particular the square root lies between $\sqrt{3/2}$ and $\sqrt2$. If the last exit is marked, then
\bel{eq:lamantin-point-opposition}
 \Bigl|\frac{P_c-\theta P_a-\theta e_{ac}+\omega(\chi_c-\chi_a)}
                {\alpha_c}
       +\det(U_0)\sqrt{2(1-\lambda\theta)}\Bigr|
 \leq C L\lambda\,\frac{|A_c^-|}{N}+O_L(e^{-c_1' N}).
\ee
\end{proposition}

\begin{proof}
\noindent{\bf 1.} \emph{The two weights.}
We insert $V_c=P_c+x_c+v_c\chi_c$ and the definition of $e_{ac}$. The first equality follows from $\theta v_a=\lambda v_c=\omega$. This calculation uses the difference of the full expressions~\eqref{eq:three-source-terms}, with $E_c$ in $\chi_c$ and $E_a$ in $\chi_a$.

\vskip.2cm
\noindent{\bf 2.} \emph{A common null direction.}
Let $d_h=\rho(l_h)$. Between the two entrances the velocity undergoes two permutations, up to rapidly decreasing errors in $d_a$. At $a$ the radial pairing $-G(\va,\vb)\asymp1$ and the logarithmic bound for the unit position give the Euclidean lower bound $|\vb(l_a)|\gtrsim d_a^{-1}(1+\log d_a)^{-p}$. At $c$ the upper bound is $C d_c^{-1}(1+\log d_c)^p$ by the folded velocity estimate in Lemma~\ref{lem:lamantin-transport-scale}. Thus $d_a\gtrsim d_c(1+\log d_c)^{-2p}$, and powers of $d_a^{-1}$ are exponentially small in $N$.

Write $v=U_0 k(\xi)$, $v'=U_0 k'(\xi)$ and put $\delta_1=v^1-v^2$, $\delta_2=v^2-v^3$, with $\delta_1',\delta_2'$ the corresponding differences for $v'$. The prime here differentiates the null parametrization only. The two permutations send $(v^1,v^2,v^3)$ to $(v^2,v^3,v^1)$. By the common velocity comparison there is a single $\gamma\asymp L^{-1}$ such that
\begin{equation*}
 (v_a,v_c)=\gamma(\delta_1,\delta_2)+O_m(d_a^{-m})
\end{equation*}
for every fixed $m$. Both $\delta_1,\delta_2$ are positive by the speed margin~\eqref{eq:three-log-speed}. In particular $\delta_1+\delta_2$ has a polynomial lower bound. We use the decomposition of Step~{\bf 2} of Proposition~\ref{prop:lamantin-point-affine} at both entrances. With the last direction at both entrances,~\eqref{eq:lamantin-transverse-scale} and the differentiated null constraint give $\alpha_h=\pm\mathfrak a(l_h)/L+O_m(d_a^{-m})$ for $h=a,c$. The sign is the same since $k'(\xi)$ represents the same unit vector modulo the common null line. Thus $\alpha_a-\alpha_c=O_L(e^{-c_2N})$ by~\eqref{eq:lamantin-scale-bounds}. The parallel terms cost $O_L(e^{-c_2 N})$ by the bounds on $v_a,v_c$, after decreasing $c_2$. We obtain
\begin{equation*}
 x_a=-\alpha_a \delta_1'+O_L(e^{-c_2 N}),\qquad
 x_c=-\alpha_c \delta_2'+O_L(e^{-c_2 N}).
\end{equation*}
The differences $\delta_1^\prime,\delta_2^\prime$ are bounded. Indeed, let $w$ be the unfolded mirror form at either crossing and set $k_\pm=P\pm\omega_D$. At the crossing parameter $s$ the mirror equation reads $e^sw(k_+)+e^{-s}w(k_-)=0$. In the null frame with $G(k_+,k_-)=-2$ and transverse unit vector $\mathsf n$, one has $w(\mathsf n)^2=2+w(k_+)w(k_-)\leq2$ since $w(k_+)w(k_-)\leq0$. The added null component contributes a bounded multiple of the corresponding $\delta_i$. Thus
\begin{equation*}
 \lambda x_c-\theta x_a
  =\alpha_c\frac{\delta_2 \delta_1'-\delta_1 \delta_2'}{\delta_1+\delta_2}+O_L(e^{-c_1N}).
\end{equation*}

\vskip.2cm
\noindent{\bf 3.} \emph{Orientation and size.}
Let $e=(1,1,1)/\sqrt3$ and let $\pi$ denote Euclidean projection onto $e^\perp$. In these coordinates the Lorentzian form is Euclidean on $e^\perp$ and $G(e,e)=-2$. Since $v$ is null, $G(v,v')=0$ and $G(v',v')=1$, the component of $\pi v'$ perpendicular to $\pi v$ in this plane has length one. Indeed the squared length of its parallel component is $2(v'\cdot e)^2$ by orthogonality to $v$. Hence
\begin{equation*}
 |\delta_2 \delta_1'-\delta_1 \delta_2'|
 =\sqrt3\,|\det(v,v',e)|
 =\sqrt3\,|\pi v|
 =\sqrt{2(\delta_1^2+\delta_1\delta_2+\delta_2^2)} .
\end{equation*}
The signed numerator is $-\sqrt3\det(v,v',e)$. The sign of $\det(k(\xi),k'(\xi),U_0^{-1}e)$ is negative. The third vector is future timelike and cannot belong to the plane perpendicular to $k(\xi)$. By continuity we can take this vector equal to $e$ and evaluate at $\xi=0$. This gives the sign $\det(U_0)$ for the numerator. Division by $\delta_1+\delta_2$ gives the second identity in~\eqref{eq:lamantin-point-return}, since $\delta_1/(\delta_1+\delta_2)$ equals $\lambda$ up to rapidly decreasing errors. Finally~\eqref{eq:lamantin-local-strip} gives $|\lambda V_c|\leq 2\lambda b_N|A_c^-|$, which proves~\eqref{eq:lamantin-point-opposition}.
\end{proof}

\subsection{The measure of small exits at a return through wall \texorpdfstring{$3$}{3}}
\label{subsec:lamantin-return-measure}

\paragraph{The two normal speeds.}
In spatial dimension $3$, use the preparation with $B_L=L$, the set $G$ of Proposition~\ref{prop:lamantin-one-set} and the stopped estimates of Proposition~\ref{prop:lamantin-point-return}. We consider completed returns through walls $2,3,2$ with the first marked exit at the last passage. We require the free bounds and transfers of Lemma~\ref{lem:lamantin-summable-algebraic} through that exit. Write $\psi_h=E_h\log|S(l_h)|$ at $h=a,c$, with spatial derivatives taken at fixed time.

Fix $L$ and take $N\geq N_0$ dyadic, with $N_0$ sufficiently large depending on $L$. Let $\mathcal R_N$ consist of first marks in $G$ at consecutive walls $2,3,2$ with indices $a,j,c$, $N\leq k_c<2N$ and $\lambda|A_c^-|\leq c_*N/L$ for a fixed $c_*>0$. We keep $\lambda,\theta,\omega$ as in~\eqref{eq:lamantin-point-weights}. For the terminal weight we use a different letter $\beta_c$ for $\theta_*$ in~\eqref{eq:lamantin-terminal-data}. Thus we set
\bel{eq:lamantin-return-parameters}
 \beta_c=\min\{1,(s_c^*)_+/v_c\},\qquad
 \alpha=(1+\beta_c)/2,\qquad R_N=\frac{N}{L\ell(N)^{1/8}} .
\ee
The weight $\alpha$ is distinct from the signed transverse component $\alpha_c$. In the measure estimates below $\nu$ denotes either the original measure $\mu$ or the probability $\sigma_b$ of Lemma~\ref{lem:lamantin-point-cost} on any one segment. In the latter case we intersect all sets with that segment and keep $b$ fixed for the entire tail.

\begin{lemma}[Unequal speeds at the two passages]\label{lem:lamantin-return-ratios}
For $0<\delta<1$ one has
\bel{eq:lamantin-return-ratios}
 \begin{aligned}
 \nu(\mathcal R_N\cap\{\lambda\leq\delta\})
     &\leq C_L N\delta^2+C_L e^{-c_1 N},\\
 \nu(\mathcal R_N\cap\{\theta\leq\delta\})
     &\leq C_L N\delta+C_L e^{-c_1 N}.
 \end{aligned}
\ee
In particular, for $0<r<1$ one has
\bel{eq:lamantin-return-small}
 \nu(\mathcal R_N\cap\{\lambda^2\beta_c\leq r\})
 \leq C_L N r+C_L e^{-c_1 N}.
\ee
\end{lemma}

\begin{proof}
\noindent{\bf 1.} \emph{The incoming endpoint.}
Write $(x,y,z)=\vb(l_a)$ and let $t$ be the real endpoint obtained from $\xi$ by $U_0$. As in Proposition~\ref{prop:lamantin-point-return}, the three speeds are $x-y,x-z,y-z$, respectively, up to rapidly decreasing errors. We use the ray ending at $\xi$ for all three mirrors. The error in replacing the incoming direction by this endpoint remains rapidly decreasing after folding by the polynomial matrix bound in the proof of~\autoref{prop:lamantin-point-affine}. The resulting null vector is proportional to $k(t)$ with positive factor. Indeed the exceptional direction at infinity has equal first two components and is excluded by the speed margin. The three differences and $y+z$ are proportional, up to rapid errors, to $2t-1,2t-t^2,1-t^2$ and $(1-t)^2$, respectively. The speed margins therefore imply $1/2<t<1$. Since $s_c^*=y+z$ to the same accuracy, the parametrization preceding~\eqref{eq:lamantin-point-affine} gives
\bel{eq:lamantin-return-angle}
 (\lambda,\theta,\beta_c)
 =\Bigl(\frac{2t-1}{2t-t^2},\frac{1-t^2}{2t-t^2},\frac{1-t}{1+t}\Bigr)
    +O_m(d_a^{-m})
\ee
for every fixed $m$, where $d_i=\rho(l_i)$. Here we use the speed lower bound~\eqref{eq:three-log-speed} when dividing. Thus $\beta_c\asymp\theta$, $\lambda\asymp t-1/2$ and $\theta\asymp1-t$.

\vskip.2cm
\noindent{\bf 2.} \emph{The preceding crossing.}
The crossing before $a$ is at wall $1$. Indeed the transpositions at walls $2,3$ cannot occur four times consecutively, since each removes one inversion of the three velocity components. The same wall cannot occur twice in succession. A word starting at $a$ would give only a fixed outgoing matrix, contrary to~\eqref{eq:lamantin-point-range} for large $N$.

In the coordinates~\eqref{eq:triangle-upper-half}, write the boundary action of $U_0^{-1}$ as
\begin{equation*}
 t\longmapsto \xi=\frac{A t+B'}{C t+D},\qquad
 AD-B'C=\pm1 ,
\end{equation*}
with integral entries and $C\geq0$. The case $C=0$ gives only finitely many matrices since $t,\xi$ are bounded. In the frame before $a$ the ray crossed the line of real part zero and then the line of real part $1/2$. The transformed starting chamber lies in $\{\Re\zeta\leq0\}$, since no mirror cuts its interior. Its ideal vertex $U_0\infty=-D/C$ therefore gives $D\geq0$. For $H=C+D$, the height formula applied to the fixed point of the upper half-plane $(r_2r_3r_2)^{-1}O$ gives $Y_U\asymp H^{-2}$ for $U=r_2r_3r_2 U_0$. By~\eqref{eq:lamantin-point-range} we have $e^{c_2N}\leq H\leq e^{C_2N}$.

Let $X+iY$ be the transformed starting point. Compactness before transformation gives $|X+D/C|+Y\lesssim C^{-2}$, and $X\leq0$. If $s$ is the backward endpoint, the circle equation gives $X-s=Y^2/(t-X)$. At wall $2$ the height is at least $\sqrt3/2$, so we obtain
\bel{eq:lamantin-return-cross}
 \frac34\leq(1/2-s)(t-1/2)\lesssim (H/C)(t-1/2).
\ee
In particular $\lambda\leq\delta$ requires both an interval of length $O(\delta)$ for $t$ and $C\lesssim\delta H$.

\vskip.2cm
\noindent{\bf 3.} \emph{Counting over one cylinder.}
Take $J$ as in Lemma~\ref{lem:lamantin-point-packing}, decreasing $\epsilon_0$ so that $|J|\geq e^{-c_2 N/2}$ for large $N$. For ordinary length we may take $J=I$. In a range $R\leq H<2R$ the condition $\xi\in J$ gives $\bigl|\xi-A/C\bigr|\lesssim1/(CR)$. For given $C$ there are $O(1+|J|C)$ choices of $A$. For each sign of the determinant, $D$ lies in one residue class modulo $C$ and $B'$ is then fixed. With $C\lesssim\delta R$ the number of matrices is at most
\begin{equation*}
 C_3'\sum_{1\leq q\leq C_4'\delta R}(1+|J|q)(1+R/q)
 \lesssim |J|\delta R^2+R\log(2R).
\end{equation*}
The derivative in absolute value is $(Ct+D)^{-2}\lesssim R^{-2}$. Each matrix therefore costs length $O(\delta/R^2)$. For $\theta\leq\delta$ we use the same length and count all $C\leq2R$. After division by $|J|$ the error is exponentially small. There are $O_L(N)$ dyadic ranges. Conditional domination by normalized length in the proof of Lemma~\ref{lem:lamantin-point-cost} gives~\eqref{eq:lamantin-return-ratios} for $\sigma_b$. The spatial comparison~\eqref{eq:lamantin-spatial-chart} and integration give it for $\mu$. Finally $\lambda\leq1/2$ implies $\beta_c\gtrsim1$, while for $\lambda>1/2$ we have $\lambda^2\beta_c\gtrsim\theta$. These two cases give~\eqref{eq:lamantin-return-small}.
\end{proof}

\paragraph{The sign required of the earlier changes.}
We now use the hypotheses of Proposition~\ref{prop:lamantin-terminal-weight} and Lemma~\ref{lem:lamantin-terminal-size} through $r_c$, including the derivative estimates there. The two comparisons in~\eqref{eq:lamantin-terminal-size} hold along the observed ray, without discarding histories by~\eqref{eq:26-mass-envelope}. For $i=a,c$ define
\bel{eq:lamantin-return-sums}
 D_{<i}=-\sum_{h<i}L_h(\alpha),\qquad
 J_{<i}=\sum_{\substack{h<i\\A_h=2}} v_h(s_h^*)_+\chi_h^2 .
\ee
Both sums use the weights calculated through $c$ in~\eqref{eq:lamantin-terminal-weights}--\eqref{eq:lamantin-terminal-third}, even when $i=a$. In particular $D_{<a}$ is evaluated with the last two speeds at wall $2$ still included in the coefficients. We make no independence assumption on these sums.

\begin{proposition}[A necessary negative sum before the last entrance]\label{prop:lamantin-return-cost}
Under the preceding hypotheses there is a constant $\kappa>0$ such that
\bel{eq:lamantin-return-cost}
 \nu\bigl(\mathcal R_N\cap
 \{D_{<c}<\kappa(R_N^2+\beta_c P_c^2+J_{<c})\}\bigr)
 \leq C_L\,\frac{\ell(N)^{1/4}}{N}.
\ee
\end{proposition}

\begin{proof}
\noindent{\bf 1.} \emph{The size of the two traces.}
Write $B_i=B(l_i)$ and use $B_+,P_+$ at $r_c$ as in~\eqref{eq:lamantin-terminal-data}. On $\mathcal R_N$ we have
\bel{eq:lamantin-return-bounds}
 |B_a|+|B_c|+|B_+|+|x_a|+|x_c|\lesssim L^{-1},
 \qquad |P_+|\lesssim(\lambda L)^{-1}.
\ee
Indeed $U_0 k(\xi)=k(t)/(Ct+D)^2$ by the height formula. Differentiating this identity and using $|dt/d\xi|=(Ct+D)^2$ gives $|U_0 k'(\xi)|\lesssim1$, since $C/(Ct+D)\leq2$. All remaining matrices through $c$ are permutations. The decomposition in Step~{\bf 2} of Proposition~\ref{prop:lamantin-point-affine} at the two entrances and the change $B_+-B_c=x_c$ up to rapid errors give the first estimate. This estimate does not require the restriction on the width. For the second we use $P_+=2A_c^- Z_c^+$ up to rapid errors, protection at wall $2$, $|Z_c^+|\lesssim N^{-1}$ and the width defining $\mathcal R_N$.

\vskip.2cm
\noindent{\bf 2.} \emph{The positive contribution from the preceding intervals.}
Put
\begin{equation*}
 \mathcal D=q(t_0)^2+\frac{\mathfrak a(r_c)^2}{L^2}\Pi_c(\alpha).
\end{equation*}
Then $\mathcal D\geq c_3 R_N^2$. Indeed the time index $k$ of $r_c$ satisfies $N\leq k\leq 2N+1$ by the duration estimate. The mass up to the beginning of that interval includes the mass before the group. By~\eqref{eq:lamantin-one-count} and~\eqref{eq:lamantin-terminal-size} we obtain
\begin{equation*}
 L^2 R_N^2\lesssim W(2^N,l_c)^2\leq W(2^k,r_c)^2
 \lesssim L^2+\Pi_c(\alpha).
\end{equation*}
The term $L^2$ on the right is negligible compared with $L^2 R_N^2$ for large $N$ at fixed $L$. We use $\mathfrak a(r_c)\asymp1$ from the transport estimate~\eqref{eq:lamantin-scale-bounds}.

\vskip.2cm
\noindent{\bf 3.} \emph{The cost of a small quadratic coefficient.}
By~\eqref{eq:lamantin-return-angle} the choice~\eqref{eq:lamantin-return-parameters} gives $z_*=0$ for large $N$. The possible negative parts of the earlier $s_h^*$ give a total error $o_L(1)$ as in Proposition~\ref{prop:lamantin-terminal-weight}. Applying the terminal identity and its trace formula to the same weight, we obtain
\begin{equation*}
 \begin{aligned}
 \mathcal D-D_{<c}+J_{<c}
 &= B_c^2-\beta_c P_c^2+
 P_c\bigl((1+\beta_c)(P_+-B_+)+(\beta_c-1)B_c\bigr)+o_L(1)\\
 &\leq -\frac{\beta_c}{2}P_c^2+\frac{C}{L^2\lambda^2\beta_c}+o_L(1).
 \end{aligned}
\end{equation*}
Thus the event in~\eqref{eq:lamantin-return-cost} for small fixed $\kappa$ requires $\lambda^2\beta_c\lesssim \ell(N)^{1/4}/N^2$. The measure bound follows from~\eqref{eq:lamantin-return-small}.
\end{proof}

\paragraph{Stopping the sum before the first of the three passages.}
The sum in~\eqref{eq:lamantin-return-cost} includes the middle wall. We next remove all three passages from the sum. This determines the sign of the change of the logarithmic derivative relative to $P_a$ when the earlier sum is insufficient.

\begin{proposition}[A necessary change of the logarithmic derivative]\label{prop:lamantin-return-before}
Keep the hypotheses of Proposition~\ref{prop:lamantin-return-cost} except for the width restriction $\lambda |A_c^-|\leq c_*N/L$. At the first marked exit of a completed return through walls $2,3,2$ with $N\leq k_c<2N$, put $\gamma=2x/(v_a+v_c)$, where $x=\vb^1(l_a)$. For constants $c_5,C>0$ and all sufficiently large $N$ one has
\bel{eq:lamantin-return-before}
 D_{<a}-\gamma P_a v_c(\psi_c-\psi_a)
 \geq c_5(R_N^2+P_a^2+J_{<a})-C P_+^2 .
\ee

\end{proposition}

\begin{proof}
\noindent{\bf 1.} \emph{Removal of the last changes.}
We keep $\mathcal D$ from the preceding proof. The angle calculation, the equality $z_*=0$ and the lower bound for $\mathcal D$ all precede any use of the width restriction. We claim that
\bel{eq:lamantin-return-cut}
 (P_a-B_a)^2+2xP_a\chi_a
 =\mathcal D-D_{<a}+J_{<a}+o_L(1).
\ee
In the local calculation we omit rapidly decreasing errors, which remain negligible after the polynomial multiplications. At $j$ the term~\eqref{eq:lamantin-terminal-third} is $\Delta_j(q^2)+4\alpha v_c\Delta_j K_2$, since the only later passage is at wall $2$. At $a$ the formula~\eqref{eq:lamantin-terminal-remainder} has $r=0$ and $p=-\alpha v_c$. The transfers in Lemma~\ref{lem:lamantin-final-square} give
\begin{equation*}
 \begin{aligned}
 L_a(\alpha)&=2\chi_a(-v_a B_a+\alpha v_c x_a),\\
 \Delta_a(q^2)&=2v_a\chi_a(P_a-B_a)+v_a^2\chi_a^2,\qquad
 2\Delta_a K_2=\chi_a(x_a+v_a\chi_a).
 \end{aligned}
\end{equation*}
Up to rapidly decreasing errors, $2\alpha v_c=v_c+s_c^*=2y$, so $v_a+2\alpha v_c=s_a^*$ and $v_a+\alpha v_c=x$. Subtracting $L_a(\alpha)+v_a s_a^*\chi_a^2$ from $\Delta_a(q^2)+4\alpha v_c\Delta_a K_2$ leaves $2v_aP_a\chi_a$. The incoming term $4\alpha v_c K_2(l_a)$ adds $2\alpha v_cP_a\chi_a$. This proves~\eqref{eq:lamantin-return-cut} by~\eqref{eq:lamantin-terminal-identity}, including the free transfers.

\vskip.2cm
\noindent{\bf 2.} \emph{Substitution of the marked value.}
Put $\gamma=2x/(v_a+v_c)$. By~\eqref{eq:lamantin-return-angle}, $\gamma=2/(2-t)$ up to rapid errors, so that $\gamma-1$ is bounded below by a positive constant. The definition of $e_{ac}$ and the final transfer give
\begin{equation*}
 (v_a+v_c)\chi_a
 = P_+-P_a-x_a-x_c-e_{ac}-v_c(\chi_c-\chi_a)
     +O_m(d_a^{-m}).
\end{equation*}
The change at wall $3$ gives $e_{ac}=-I_j\vS_1{}^3(l_j)T(l_j)/2$ up to rapid errors, with $I_j=v_j/C_3(l_j)$. By the free bounds, the active margin and~\eqref{eq:three-source-terms}, $|e_{ac}|+v_c|(\chi_c-\chi_a)-(\psi_c-\psi_a)|\lesssim_L d_a^{-1}(1+\log d_c)^p$ for a fixed $p$. Substitute into~\eqref{eq:lamantin-return-cut}. The coefficient of $P_a^2$ on the left becomes $-(\gamma-1)$. The first bound in~\eqref{eq:lamantin-return-bounds} is independent of the width, so the remaining terms, apart from $-\gamma P_a v_c(\psi_c-\psi_a)$, cost at most $C|P_aP_+|+O_L(1+|P_a|)$. Absorb half of $(\gamma-1)P_a^2$ by Young's inequality and the bounded error into $\mathcal D\gtrsim R_N^2$. This gives~\eqref{eq:lamantin-return-before}.
\end{proof}

\subsection{Transverse variation at a fixed ideal endpoint}
\label{subsec:lamantin-fiber-return}

\paragraph{The sign on a spatial slice.}
In the billiard-time gauge we use the full free estimates and logarithmic thickness of Proposition~\ref{prop:three-entry-directions}, the bounds~\eqref{eq:three-two-traces} at both traces of each completed passage through $r_c$, $|C_3(l_j)|\geq c_0/2$, and the transfers~\eqref{eq:three-transfer-table} through one spatial derivative. Write $F_h=\ve_2(l_h)$, $W_h=\vS_1{}^3(l_h)$ and $S_h=S(l_h)$. We use $U_h$ for the supremum of the speed on the spatial domain and $v_h$ for its value at the center.
The transfers give $S_c=S_a-I_jW_a$, $E_j=E_a$ and $E_c=E_a+I_j F_c$ up to rapid errors. We take all spatial derivatives at fixed times. Differentiating the first equality in the direction $E_a$ and retaining the change of frame gives, for any fixed $m$,
\bel{eq:lamantin-return-fields}
 \begin{aligned}
 S_c(\psi_c-\psi_a)
 &= I_j(F_c S_c+F_a S_a)+I_j W_a\psi_a-W_a E_j I_j\\
 &\quad-I_j(F_a S_a+E_a W_a)+O_m(d_a^{-m}).
 \end{aligned}
\ee
The plus sign between the two transverse derivatives results from using the first momentum constraint at $a$.

We consider the same first marks as in Proposition~\ref{prop:lamantin-return-before}, with the width restriction
\bel{eq:lamantin-fiber-width}
 |A_c^-|\leq c_7 N R_N,\qquad R_N=\frac{N}{L\ell(N)^{1/8}},
\ee
where $c_7>0$ is sufficiently small. Denote this set by $\mathcal B_N^{\rm ret}$. We keep $D_{<a}$ and $J_{<a}$ with the terminal weight at $c$ as in~\eqref{eq:lamantin-return-sums}. All comparisons at this return preceding the use of the width in~\eqref{eq:lamantin-return-bounds} apply unchanged. In particular $d_a,d_j,d_c$ agree up to powers of $N$. Below $p$ denotes a fixed exponent which may increase from line to line.

\paragraph{Coordinates and traces on the reached set.}
Write $y=(x^1,x^2,u)$ and use $(x^1,x^2,\xi)$ on the common cylinder $I$ in the proof of Proposition~\ref{prop:lamantin-one-set}. Denote differentiation in $x^p$ at fixed $\xi$ and fixed other horizontal coordinate by $\partial_p^\parallel$, $p=1,2$. When applied to an incoming trace it differentiates the entrance time as well. The fields $\ve_i$ always act at fixed time.

\begin{lemma}[Derivatives tangent to a slice]\label{lem:lamantin-fiber-directions}
For the preparation above, the change to $(x^1,x^2,\xi)$ and its inverse are uniformly Lipschitz. Let $\gamma_{g,h}$ be the coefficient of $\ve_g(l_h)$ in the tangent field $\partial_g-(\partial_g\xi/\partial_u\xi)\partial_u$. Then $\gamma_{g,h}=1+o_L(1)$. Almost everywhere on the reached set, for $g=A_h=1,2$ at a completed passage, with $G_h=\log|C_g(l_h)|$, one has
\bel{eq:lamantin-fiber-directions}
 \bigl|\gamma_{g,h}\ve_g(l_h)G_h-\partial_g^\parallel G_h\bigr|
 \lesssim_L d_h(1+k_h)^p .
\ee
At the return, with $S_h=S(l_h)$ and $F_h=\ve_2(l_h)$, one has
\bel{eq:lamantin-fiber-shear}
 \gamma_{2,c}(F_c S_c+F_a S_a)
   =\partial_2^\parallel(S_c+S_a)+O_L\bigl(N^p(d_c+v_a|\partial_2^\parallel G_a|)\bigr).
\ee
\end{lemma}

\begin{proof}
\noindent{\bf 1.} \emph{The coordinates.}
One can start the radial comparison at the same scale on the entire box. Indeed~\eqref{eq:elephant-seed} gives $\rho_0^2/L^2=22+2\kappa u-2\kappa^2 u^2$ before perturbation, and $|\kappa u|<1/4$. The strict bounds persist in the prepared neighborhood. The proof of Lemma~\ref{lem:lamantin-spatial-cutoff} applies along segments in each coordinate direction. In fact the derivative of the increment and the Lipschitz estimate for the margin use only the polynomial spatial bounds, also in the two horizontal directions. Extension by zero after multiplication by the cutoff gives a summable series of Lipschitz constants on the box. Before the increments, the ideal endpoint of the seed depends only on $u$ by~\eqref{eq:elephant-seed}. The approximation of Proposition~\ref{prop:lamantin-direction} is small in one spatial derivative. Thus $|\partial_u\xi|\gtrsim1$ and $|\partial_1\xi|+|\partial_2\xi|=o_L(1)$ almost everywhere. The inverse estimate follows by~\eqref{eq:lamantin-spatial-chart} and the horizontal Lipschitz bound.

\vskip.2cm
\noindent{\bf 2.} \emph{Removing the normal derivative.}
For a spatial function at fixed time the tangent fields are
\begin{equation*}
 Z_p=\partial_p-\frac{\partial_p\xi}{\partial_u\xi}\partial_u .
\end{equation*}
By the triangular frame of Definition~\ref{def:Iwasawa} in the coordinates of Proposition~\ref{prop:three-start}, the fields at an entrance have the form
\begin{equation*}
 \ve_1=\partial_1,\qquad F=\partial_2+f\partial_1,\qquad
 E=\partial_u+b_1\partial_1+b_2\partial_2
\end{equation*}
with bounded coefficients. Thus $Z_1$ is a linear combination of $\ve_1,F,E$ with coefficient $1+o_L(1)$ on $\ve_1$, and $Z_2$ has coefficient $1+o_L(1)$ on $F$. We keep these coefficients in~\eqref{eq:lamantin-fiber-directions} since the derivative in the remaining direction can be large. The other two derivatives of $G_h$ are bounded by $C_L d_h(1+k_h)^p$ by~\eqref{eq:three-two-traces} and~\eqref{eq:three-log-speed}. The displacement of the entrance costs a rapidly decreasing error by the switching identity~\eqref{eq:lamantin-time-rule}. Its spatial numerator has polynomial size, and the time derivative of the coefficient at the switch decreases faster than any power, as in Step~{\bf 2} of Lemma~\ref{lem:lamantin-displacement}. The active margin permits division. This proves~\eqref{eq:lamantin-fiber-directions}.

\vskip.2cm
\noindent{\bf 3.} \emph{The two coefficients of the tangent field.}
We have $\gamma_{2,h}=1+b_2(l_h)\partial_2\xi/\partial_u\xi$. The transfer of $E$ at $j$ gives $|\gamma_{2,c}-\gamma_{2,a}|\lesssim_L v_j$ up to rapid errors. Multiplying~\eqref{eq:lamantin-fiber-directions} by $S_h$ at $a,c$ and using $v_j\lesssim N^p v_a$ by the speed margin proves~\eqref{eq:lamantin-fiber-shear}. This argument uses the same differential of the extended coordinate at both entrances.
\end{proof}

\paragraph{The contribution of earlier entrances.}
At any reached entrance $i$ let
\bel{eq:lamantin-fiber-past}
 H_i^\parallel=\sum_{\substack{h<i\\ A_h=1,2}}v_h|\partial_{A_h}^\parallel G_h| .
\ee
This quantity uses only earlier completed reflections. In particular no derivative is required at an unobserved exit. Put $g_{ac}=\log|S_a+S_c|$ on the return. The active margin and $S_c-S_a=-I_jW_a$ up to rapid errors give $S_a/S_c=1+O_L(e^{-c_8N})$. Thus $g_{ac}$ is defined and $|g_{ac}|\lesssim_L\ell(N)$.

\begin{proposition}[A signed variation at the return]\label{prop:lamantin-fiber-cost}
For the stopped three-dimensional developments above, at almost every point of $\mathcal B_N^{\rm ret}$ one has
\bel{eq:lamantin-fiber-identity}
 \begin{aligned}
 v_c(\psi_c-\psi_a)
 &=\frac{v_c I_j}{\gamma_{2,c}}\,\frac{S_a+S_c}{S_c}\,
                       \partial_2^\parallel g_{ac}+\mathcal E_{ac},\\
 |\mathcal E_{ac}|&\lesssim_L N^p(d_c^{-1}+d_c^{-2}H_c^\parallel).
 \end{aligned}
\ee
There exists $\kappa_2>0$ such that if
\bel{eq:lamantin-fiber-deficit}
 D_{<a}<\kappa_2(R_N^2+P_a^2+J_{<a}),
\ee
then $P_a\ne0$ and, with $\epsilon_{ac}=-\operatorname{sgn}(P_a I_j)$, one has
\bel{eq:lamantin-fiber-cost}
 R_N+|P_a|\lesssim_L
 v_c v_j\,(\epsilon_{ac}\partial_2^\parallel g_{ac})_+
       + N^p d_c^{-2} H_c^\parallel .
\ee
\end{proposition}

\begin{proof}
\noindent{\bf 1.} \emph{Contraction and momentum at the center.}
Write $B_i'=\sum_{h<i}v_h|\ehat G_h|$ using the spatial derivative at fixed time, with $G_h=\log|C_{A_h}(l_h)|$ also at wall $3$. We first prove
\begin{equation*}
 B_i'\lesssim_L (1+k_i)^p+H_i^\parallel .
\end{equation*}
The contraction argument of~\eqref{eq:three-entry-contraction} can be performed at the center throughout. Indeed the differentiated displacement paired with the reflected velocity adds $Xu_h-u_h XG_h$ for each reference field $X$, up to summable errors. The flight term is negligible by the differentiated free constraint. The sum of $|Xu_h|$ is bounded by a power of $1+k_i$ by the free bounds and the count. The first two momentum constraints as in~\eqref{eq:three-entry-two-constraints} consequently give
\bel{eq:lamantin-fiber-momentum}
 |F_i S_i+E_i W_i|+|E_i C_3(l_i)|
 \lesssim_L (1+k_i)^p+B_i'.
\ee
At walls $1,2$ the two controlled directions in~\eqref{eq:three-two-traces} and Lemma~\ref{lem:lamantin-fiber-directions} bound the increment of $B_i'$ by $C_L((1+k_h)^p+v_h|\partial_{A_h}^\parallel G_h|)$. At wall $3$ the two controlled directions now leave $E_h G_h$. Dividing~\eqref{eq:lamantin-fiber-momentum} at $h$ by the active margin bounds the increment by $C_L(1+k_h)^p(1+v_h B_h')$. The product of the resulting factors $1+C_L(1+k_h)^p v_h$ is bounded, since the speeds are $O_L((1+k_h)^p2^{-k_h/2})$ and the count is polynomial in $1+k_h$. Iteration proves the desired bound.

\vskip.2cm
\noindent{\bf 2.} \emph{The two transverse terms.}
We multiply~\eqref{eq:lamantin-return-fields} by $v_c/S_c$. The velocity decomposition at this return gives $|E_j u_j|\lesssim_L1$. Using Step~{\bf 1} and $|C_3(l_j)|\geq c_0/2$ in the quotient rule, we obtain
\begin{equation*}
 |E_j I_j|\lesssim_L 1+v_j(N^p+H_c^\parallel).
\end{equation*}
The term $I_jW_a\psi_a$ costs $O_L(N^p/d_c)$ after multiplication, since $|\psi_a|\lesssim_L d_c N^p$. The term containing the first constraint costs $O_L(N^p d_c^{-2}(1+H_c^\parallel))$. The error from~\eqref{eq:lamantin-fiber-shear} satisfies the stated estimate since $v_a|\partial_2^\parallel G_a|\leq H_c^\parallel$. We retain the exact coefficient of $\partial_2^\parallel g_{ac}$, which gives~\eqref{eq:lamantin-fiber-identity}.

\vskip.2cm
\noindent{\bf 3.} \emph{The width at the exit.}
In~\eqref{eq:lamantin-return-before} we have $|P_+|\lesssim |A_c^-|/N$ up to rapid errors by protection of the active shear and the first mark on the outgoing torsion. Thus~\eqref{eq:lamantin-fiber-width} with small $c_7$ permits absorption into $c_5 R_N^2/2$ for all large $N$. Under~\eqref{eq:lamantin-fiber-deficit}, using $4/3\leq\gamma\leq2$ up to rapid errors and fixing $\kappa_2<c_5/2$, we conclude that
\begin{equation*}
 -P_a v_c(\psi_c-\psi_a)\gtrsim R_N^2+P_a^2+J_{<a}.
\end{equation*}
Dividing by $|P_a|$ and using the positive sign of $(S_a+S_c)/(\gamma_{2,c} S_c)$ in~\eqref{eq:lamantin-fiber-identity} proves~\eqref{eq:lamantin-fiber-cost}.
\end{proof}

\paragraph{Counting the crossings of a level.}
We take the product of the original preparation, normalized length in the two horizontal coordinates and the single probability $\sigma_b$ on $I$ used in Lemma~\ref{lem:lamantin-point-cost}. Denote it by $\bar\sigma_b$. The same cylinder and the same restrictions on the digits are used on every segment. The change to center coordinates is by the inverse of the map in Lemma~\ref{lem:lamantin-fiber-directions}. In particular the density of $\sigma_b$ never has to be differentiated. The estimates below also hold with normalized length on $I$ in place of $\sigma_b$.

For a function $f$ given by a regular trace on a measurable set $D$, let $\mathcal L_p(f,D)$ be the following integral. Fix the preparation, $\xi$ and the other horizontal coordinate. For each real $z$ count the points of $D$ on this line with $f=z$ and $\partial_p^\parallel f\ne0$. Integrate the count in $dz$ and in the fixed variables with the preceding product measure, dividing by the length of the $x^p$ interval. Use a superscript $+$ and a sign $\epsilon$ to retain only the points with $\epsilon\partial_p^\parallel f>0$. If several traces are listed, add their counts with multiplicity. For the signed count we have
\bel{eq:lamantin-fiber-level}
 \mathcal L_p^+(f,D,\epsilon)
   =\int_D(\epsilon\partial_p^\parallel f)_+\,d\bar\sigma_b .
\ee
The unsigned formula has $|\partial_p^\parallel f|$ in the integral. Indeed, near each regular entrance, finite continuation to the weaker levels gives a local trace at neighboring centers. The switching derivative is nonzero and the graph at fixed $\xi$ is Lipschitz. On each line we may thus use the one-dimensional change of variables with multiplicity on a countable cover by intervals where the trace for the given word and crossing number is Lipschitz. We partition the measured set among these intervals before adding the integrals. We use completed measures and the joint measurability of the stopped observations. Null sets of nondifferentiability can be discarded since $\sigma_b$ is absolutely continuous for each fixed $b$. There is no contribution from gaps in $D$.

We use two counts. For each integer $k\geq0$ let $\mathcal U_k$ be the sum of $\mathcal L_{A_h}(G_h,D_h^{\rm ent})$ for walls $1,2$ with $k_h=k$. Here the domain $D_h^{\rm ent}$ includes the condition on $k_h$ and consists of centers in $G$ at which that passage is completed strictly before the first mark, or completed with no mark anywhere. The conditions on the wall and index are imposed separately for each trace.

For the last return use the integer entries $C,D$ of $U_0^{-1}$ in Lemma~\ref{lem:lamantin-return-ratios}. Let $\mathcal V_{r,N}$ be the signed count $\mathcal L_2^+(g_{ac},D_{r,N},\epsilon_{ac})$, summed over the return labels. The domain $D_{r,N}$ consists of the first marks of $\mathcal B_N^{\rm ret}$ with $2^r\leq C+D<2^{r+1}$. Set $\epsilon_{ac}=0$ at $P_a=0$. In this definition we can count all crossings of the specified orientation on these domains, irrespective of~\eqref{eq:lamantin-fiber-deficit}.

\begin{proposition}[Measure of the returns with an insufficient earlier sum]\label{prop:lamantin-fiber-level}
In the setting of Proposition~\ref{prop:lamantin-fiber-cost}, denote by $\mathcal E_N$ the subset of $\mathcal B_N^{\rm ret}$ satisfying~\eqref{eq:lamantin-fiber-deficit}. For some fixed positive $c_9,C_9,p$ one has
\bel{eq:lamantin-fiber-loss}
 R_N\bar\sigma_b(\mathcal E_N)
 \lesssim_L
 \sum_{c_9 N\leq r\leq C_9 N}2^{-4r}\mathcal V_{r,N}
 +N^p\sum_{0\leq k<2N}2^{-\max(N,k)-k/2}\mathcal U_k .
\ee
Under the additional estimate~\eqref{eq:observed-speed-profile} with the hypotheses of Proposition~\ref{prop:continuation-observed-speeds}, one may omit the second sum for sufficiently large $N$.
\end{proposition}

\begin{proof}
\noindent{\bf 1.} \emph{The two speeds at the return.}
The height comparison in Lemma~\ref{lem:lamantin-return-ratios} gives the stated range of $r$. In the incoming chamber we have $U_0 k(\xi)=k(t)/(Ct+D)^2$ with $1/2<t<1$. The common velocity comparison~\eqref{eq:lamantin-common-speeds} and the two permutations give
\begin{equation*}
 v_c v_j\lesssim_L (C+D)^{-4}\lesssim 2^{-4r}.
\end{equation*}
The rapidly decreasing errors are absorbed since $r\leq C_9N$ and $d_a$ grows exponentially in $N$. The signed formula~\eqref{eq:lamantin-fiber-level} now bounds the integral of the first term of~\eqref{eq:lamantin-fiber-cost} by the first sum of~\eqref{eq:lamantin-fiber-loss}.

\vskip.2cm
\noindent{\bf 2.} \emph{Only one charge for each earlier entrance.}
If $h<c$ and $k_h=k$, then $d_c^{-2}\lesssim2^{-\max(N,k)}$ and $v_h\lesssim_L N^p2^{-k/2}$. The return is at the first mark. Thus each earlier entrance at a given center occurs at most once in the integral, even if its continuation has passed through many chambers before the mark. Using the unsigned formula for~\eqref{eq:lamantin-fiber-past} gives the second sum and proves~\eqref{eq:lamantin-fiber-loss}.

\vskip.2cm
\noindent{\bf 3.} \emph{Use of the continuation estimate.}
At the center the tangent fields have bounded coefficients. The moving time error decreases rapidly, so
\begin{equation*}
 H_c^\parallel\lesssim_L 1+\sum_{h<c}U_h\Lambda_{h,*}
 \lesssim_L 1+\Xi_{\vS}(l_c)/\ell_c
 \lesssim_L 1+d_c^{5/3}N^p .
\end{equation*}
Here we use the first spatial derivative in the definition~\eqref{eq:log-center-sum}, the profile~\eqref{eq:observed-speed-profile} at $c$ and the growth of the common amplitude. Consequently $N^p d_c^{-2}H_c^\parallel$ is exponentially small, and we absorb it into $R_N$ in~\eqref{eq:lamantin-fiber-cost} before integrating. This use of the profile is conditional. The full free trace bounds of the preceding argument are still required.
\end{proof}

\begin{corollary}[A necessary lower bound on the two incoming shear derivatives]\label{cor:lamantin-covered-return}
In the setting of Proposition~\ref{prop:lamantin-fiber-cost}, fix $L$ sufficiently large. Consider the marked returns $a,j,c$ to walls $2,3,2$ in $\mathcal E_N$. Retain the full trace hypotheses of that proposition. Suppose the left side of~\eqref{eq:observed-speed-profile}, with the common amplitude of Proposition~\ref{prop:continuation-observed-speeds}, is bounded through $l_a$ by a constant depending only on $L$, uniformly in $N$. At almost every such return, for all sufficiently large dyadic $N$ and some fixed $p$, one has
\bel{eq:lamantin-covered-return}
 \epsilon_{ac}\,\frac{S_a F_a G_a+S_c F_c G_c}{S_a+S_c}
       \gtrsim_L d_c^2 N^{-p}(R_N+|P_a|).
\ee
Consequently the subset on which the first bound of~\eqref{eq:26-shear-bridge-bound} holds uniformly at both entrances with a fixed $0<\tau<1/2$ has measure zero for all sufficiently large $N$.
\end{corollary}
\begin{proof}
\noindent{\bf 1.} \emph{The earlier entrances.}
The intervening wall is $3$, so the last possible index of~\eqref{eq:lamantin-fiber-past} is $a$. Bounding each moving trace by its first spatial derivative and the rapidly decreasing time error as in Step~{\bf 3} of Proposition~\ref{prop:lamantin-fiber-level}, we obtain
\bel{eq:lamantin-past-at-a}
 H_c^\parallel\lesssim_L 1+\sum_{h\leq a} U_h\Lambda_{h,*}
 \lesssim_L 1+\frac{\Xi_{\vS}(l_a)}{\log l_a}
 \lesssim_L 1+N^p d_c^{5/3}.
\ee
Here $d_a$ and $d_c$ are comparable up to powers of $N$. The bound on the sum uses no estimate of the profile at $c$.

\vskip.2cm
\noindent{\bf 2.} \emph{The sign at the two entrances.}
Divide~\eqref{eq:lamantin-fiber-shear} by $S_a+S_c$. The active margin and $S_a/S_c=1+O_L(e^{-c_8N})$ bound the inverse by a power of $N$ up to a constant depending on $L$. Since $F_h S_h=S_h F_h G_h$ for the fixed-time derivatives at $h=a,c$, the resulting main term is $\gamma_{2,c}$ times the quotient in~\eqref{eq:lamantin-covered-return} before multiplication by $\epsilon_{ac}$. The error is $O_L(N^p(d_c+H_c^\parallel))$. By the speed bounds $v_c v_j\lesssim_L N^p d_c^{-2}$, so after substitution in~\eqref{eq:lamantin-fiber-cost} the total error is $O_L(N^p d_c^{-1/3})$. It is absorbed by $R_N$ since $d_c$ grows exponentially in $N$. As $\gamma_{2,c}$ is positive and bounded, this proves~\eqref{eq:lamantin-covered-return}.

The frame bound and~\eqref{eq:26-shear-bridge-bound} at the two entrances would bound the quotient by $O_L(N^p d_c^{1+2\tau})$, using $2+l_h\asymp_L d_h^2$ and the comparison of the two heights. This contradicts~\eqref{eq:lamantin-covered-return} for large $N$.
\end{proof}

\end{document}